\documentclass[11pt,oneside]{book}
\usepackage[utf8]{inputenc}
\usepackage[T1]{fontenc}
\usepackage{lmodern}
\usepackage[margin=1in]{geometry}
\usepackage{amsmath,amssymb,amsthm,mathtools}
\usepackage{booktabs,longtable,array}
\usepackage{xcolor}
\usepackage{enumitem}
\usepackage[round,authoryear]{natbib}
\usepackage{hyperref}

\hypersetup{
  colorlinks=true,
  linkcolor=blue!50!black,
  citecolor=blue!50!black,
  urlcolor=blue!50!black,
  pdftitle={The Price of Being Right: A Quantitative Theory of the Limits of Market Efficiency (Edition v40.1)},
  pdfauthor={Sebastian Sonntag}
}

\makeatletter\renewcommand{\@pnumwidth}{2.2em}\makeatother

\theoremstyle{plain}
\newtheorem{theorem}{Theorem}[chapter]
\newtheorem{proposition}[theorem]{Proposition}
\newtheorem{lemma}[theorem]{Lemma}
\newtheorem{corollary}[theorem]{Corollary}
\theoremstyle{definition}
\newtheorem{definition}[theorem]{Definition}
\newtheorem{assumption}[theorem]{Assumption}
\newtheorem{certificate}[theorem]{Certificate}
\newtheorem{numresult}[theorem]{Numerical result}
\newtheorem{convention}[theorem]{Convention}
\newtheorem{result}[theorem]{Formal result}
\theoremstyle{remark}
\newtheorem{remark}[theorem]{Remark}
\newtheorem{example}[theorem]{Example}

\begin{document}

\frontmatter
% ======================================================================
% 00_front_and_intro.tex (Edition v40.1)
% Front matter and introduction: title block, abstract, executive
% overview, formal-to-informal boundary, roadmap, notation, claims ledger.
% Requires only: amsmath, booktabs, hyperref.
% ======================================================================

% Ragged-right paragraph cell for p{} columns (no array package needed).
\providecommand{\FrontCell}{\raggedright\hspace{0pt}}

\begin{center}
  {\LARGE The Price of Being Right\par}
  \vspace{0.6ex}
  {\large A Quantitative Theory of the Limits of Market Efficiency\par}
  \vspace{0.8ex}
  {\normalsize Edition v40.1\par}
  \vspace{1.6ex}
  {\large Sebastian Sonntag\par}
  \vspace{0.4ex}
  Tampere University\par
  \href{mailto:sebastian.sonntag@tuni.fi}{\texttt{sebastian.sonntag@tuni.fi}}\par
  \vspace{1.6ex}
  {\small
  Repository: \url{https://github.com/sebthedoc/the-price-of-being-right}\par
  Companion site: \url{https://sebthedoc.github.io/the-price-of-being-right/}\par
  Archive DOI (v40.1): \href{https://doi.org/10.5281/zenodo.25591132}{\texttt{10.5281/zenodo.25591132}}\par
  \footnotesize (Concept DOI resolving to the latest archived edition:
  \href{https://doi.org/10.5281/zenodo.25565264}{\texttt{10.5281/zenodo.25565264}}.)\par}
\end{center}

\vspace{1ex}

\section*{Abstract}\label{front:abstract}

If prices cannot be fully informative when information is costly, how
inefficient must they be? Fama's hypothesis and the Grossman--Stiglitz
paradox pose the question; closed-form answers exist inside particular
Gaussian equilibrium models. This monograph gives lower bounds that hold
in every equilibrium of a stated class of economy. Each bound is
conditional: it is a lower bound under the hypotheses of its own model,
which the claims ledger lists, and none is a law of all markets. The remaining
inefficiency is a budget: price error must stay large enough to pay for the
information, the trading capacity and the verification that limit it.
Four laws quantify the budget, each in its own model. (I) In
price-taking economies with any cancelling contracts, if information is valued only for the trades it
supports (the instrumental-value hypothesis (IV)) and buyers hold
date-by-date purchase rights, the buyers' aggregate risk tolerance times
the squared Sharpe ratio of the price error is at least twice the
expenditure on information. The hypothesis is derived from preferences
where it can be: it is an identity for quadratic objectives and an
inequality under convex portfolio constraints, it holds to first order
for smooth utilities at short horizons, and it fails in named classes,
by a factor of $2.20$ in a crash-warning example with exponential
utility, and for logarithmic utility by a factor of up to $2$ when the
forecast is measured against public risk and without bound when it is
measured against informed risk; news about the buyer's own exposure
adds an exact hedging excess. In continuous time, for power utility
($\gamma\ne1$) with a persistent Ornstein--Uhlenbeck forecast,
intertemporal hedging generates an exact datewise excess of first order
in the remaining horizon: for $\gamma>1$ the bound holds strictly when
forecast and return shocks are nonnegatively correlated, and fails at
every horizon when they are negatively correlated with
$4\kappa|\rho|>\sigma(1-\rho^2)$, reaching $2.23$ times the quadratic
benchmark; for discrete reports the aggregate public form requires the
public-covariance normalisation, where logarithmic utility has the
prior-dependent sharp constant $K(q)=L(q_{\min})\in[\log 2,1)$, now
proved for every finite state space; the optimality of the candidate
value functions on access schedules is proved by a verification theorem. (II) Even free information leaves a positive
error floor whenever a moving fundamental is observed through channels
of finite capacity. (III) With Gaussian values, under observable entry at a research cost $k$
strictly inside the monopoly window $\pi_2<k<\pi_1$, between the
two-insider and the one-insider profit, and with continuation play in
the affine Markov class, every pure-strategy Nash equilibrium and every
sequential subgame-perfect equilibrium has exactly one strategic
insider, and with an exponentially distributed announcement date one
third of prior variance is still unresolved at the announcement in the
limit of continuous trading. (IV) In a stationary Gaussian market in
which fixed charges are paid out of trading revenue there is a largest
sustainable charge, and active price discovery ends discontinuously
there: for every way of paying for execution capacity the error
variance jumps by an amount that is bounded below. When capacity is
rented at a constant committed level the threshold, the fold at which
the two solvent states merge and the jump are explicit, and the
time-averaged error has a competition floor of twice the marginal
capacity cost. That floor belongs to the contract. With capacity rented
on demand the best reply to a linear price is a barrier policy (value
$0.5747$ against $0.3922$ committed at the benchmark), the collapse
bound holds for all order rules of linear growth from the innovations
theorem alone without filter regularity or convergence of averages (with closed loops existing unconditionally at every positive reaction delay
$\tau>0$ and, for bounded Lipschitz rules, without delay and uniquely in
law), the fold persists with the capacity cost $k$ replaced by
$2k/\pi$ for strategies whose posterior has a deterministic shape, and
for a Brownian fundamental the static floor falls from $2k$ to $2k/3$;
for $a>0$ there is no positive floor across all adapted profiles, since
periodic public schedules of Gaussian linear bursts achieve
$V=F/\ell_G+O(F^2)$ (the exact optimum in the Gaussian linear and
deterministic-shape classes). The public schedule is not needed, since a
rule that reads its phase from the order flow attains the same rate, and
no lower bound linear in the charge holds once strategies may be
privately randomised: mirror and push decoy profiles reach
$V\le CF/\sqrt{\ln(1/F)}$ ($a>0$) and, with exact push retraction for
every $a\ge0$, $V\le CF/\ln(1/F)$ (matching the lower bound inside
deterministic push schedules), though no decoy or silent-state burst
profile is an equilibrium of the capacity game and every rational-coin
equilibrium of the push decoy has negative profit. Whether $F/\ln(1/F)$
is a lower bound across all privately adapted profiles and whether
memoryless rules have a positive floor remain open. Further results
show that a better public report can raise terminal pricing error by up
to two thirds of prior variance, that order flow can be exactly
uninformative about off-equilibrium deviations, and that delayed
verification loses power exponentially in the lag. A joint budget
theorem places research cost, rented capacity and entry in one economy,
where the floor strictly exceeds the sum of the single-cost floors. One
batch equilibrium with research, capacity, a deadline and free entry is
solved in the symmetric linear class, with monotonicity and uniqueness
of the trading-stage gap equation proved for all parameters (four
entrants at the benchmark, report error $s^*$ confirmed to 60 digits,
all residuals below $10^{-50}$); on a grid of 27 parameter points its
club error is between $1.017$ and $2.588$ times the joint floor, with
median $1.477$, so the floor is of the right order and is not attained,
and while competing vendors and open desks concentrate the excess in
under-provided research, under private own desks ($\Delta=0.01$)
research accounts for $26$ to $97$ per cent of the excess (median near
one half) and the trading gap for the rest. With independent private
signals a three-state equilibrium in closed form exists on a
one-parameter family of costs (on that closure family precise-research
net rent is positive only for $N\le3$ and the excess over the floor is
almost entirely the pricing gap), while at generic costs the exact best
response adds one private state per step in a hierarchy whose
best-response gain falls geometrically to rounding error across all 34
tested economies (the limits are numerical candidate equilibria at
generic costs: convergence is unproved and optimality of the precision is
checked only on a finite grid; in them the pricing gap remains dominant,
the research share can have either sign, and $N=4$ or $5$ insiders can
earn positive net rent). For the transition from an
unseasoned prior the equilibrium system has a solution, and a solution
is an equilibrium exactly when a tridiagonal quadratic form of round
trips is nonpositive (a condition omitted in Editions v36.0 and v37.0 and
restored in Edition v38.0), which is now proved for every solution in the
lot corner at every capacity rent, and for a moving fundamental with two
or more insiders at every capacity rent (with one insider, below an
explicit capacity threshold and outside an explicit window of states).
Four extensions show how far the strategic law survives noisy private
signals and nonlinear strategies, that the capacity fold survives
committed time-varying capacity while the floor $2k$ does not, which
part of the noise floor survives jumps, how two delayed marks combine,
and how the disclosure prediction could be tested (a plan, not yet run).
The uniqueness statements of the strategic and capacity laws are within
linear or affine strategy classes (in the strategic law symmetry among
insiders is a result, not an assumption), and the one-insider result requires that entry
be publicly observed.
Outside Gaussianity the one third becomes a functional of the law that
is never smaller than $\tfrac13$ and equals it only for the normal law,
and an identification chapter states which primitives prices, order flow
and further records determine. New sections and appendices prove
statements that were numerical or open. With dispersed signals rent
descent holds in continuous time for every number of insiders; under
hidden entry the informed rent is bounded by a function of the price
error, every equilibrium has a positive error floor (in closed form and
without symmetry, $0.2721$ of prior variance when the entry cost equals
the profit ceiling and at least $\tfrac13$ from $1.0449$ times the
ceiling, with the Poisson-pool floor $L_\infty(1)>0.611$ certified in
outward-rounded interval arithmetic), and existence is
proved in a class of capped strategies and, without a cap, only for one
potential insider and a single auction; and for a secret audit date
the minimax equality, the existence of the long-horizon limit and, under
a split budget and deterministic gain schedules, a positive first-order
value of the mark in that limit are proved.
The capacity-law profile is an equilibrium against all adapted order
rates when capacity is committed, and with capacity that reacts to the
path a profitable deviation exists; filter
regularity holds for bounded nonlinear order flow and for unbounded
linear order flow with a history-dependent loading; the linear one-shot
equilibrium is locally unique in a ball of a weighted norm, of
computer-assisted radius $0.10$ for one insider and $0.045$ for two, while
uniqueness outside that ball is open for two or more insiders; and for every value law of finite
variance and every auction interval an explicit profile with exact
Bayesian pricing is an approximate equilibrium whose error is of the
order of the interval, while for a binary value exact one-insider
equilibria exist for one auction at every belief and for two auctions
with a first-auction position limit. Algebraic and
finite-state cores are machine-checked in Lean~4; selected inequalities
are certified by outward-rounded interval arithmetic; the remaining
arguments are analytic proofs in prose; the empirical material is
descriptive.

\section*{How to review this work}\label{front:review}

This monograph has about 770 pages, and it is distributed with 133
Lean~4 modules (all registered in the six libraries of the repository's
\texttt{lakefile.lean}; Section~\ref{front:boundary}) and with the programs that produce its interval
certificates and numerical tables. A review that reads only the PDF in
a plain chat window will, in practice, read the abstract, this overview
and the claims tables, and it cannot check a proof or run a program. A
technical review needs a local checkout of the repository, or an agent
harness that can open files and execute commands in one. The entry
points are the following.
\begin{itemize}
\item \texttt{llms.txt}: a short map of what is proved, what is
 certified by computation and what is open.
\item \texttt{monograph/src/}: the full \LaTeX{} source of the chapters,
 the appendices and the bibliography.
\item \texttt{claims\_v400.json}: the headline claims in structured
 form, each with its evidence class and the place in the source that
 carries it. The register is generated from the claims ledger of
 Section~\ref{front:ledger}; where the two differ, the ledger of this
 edition governs.
\item \texttt{LEAN\_PROSE\_BRIDGE.md}: for each Lean~4 module, what the
 kernel checks and what remains an analytic proof in prose.
\item \texttt{Makefile}: local checks in one command each (document
 consistency, a scan of the Lean sources, the Lean build, and the
 certificate programs).
\end{itemize}
Three facts bear on any assessment. No statement here has been examined
by an independent human referee. Every law is a lower bound in a stated
model and is conditional on the hypotheses listed with it in
Section~\ref{front:ledger}; where a hypothesis is known to fail, the
ledger says so (for Law~I see Sections~\ref{lp:sec} and~\ref{ld:sec};
for the floor $2k$ of Law~IV see Sections~\ref{la:sec:od},
\ref{gf:sec}, \ref{cl:sec}, \ref{df:sec} and~\ref{ef:sec}). One proposition of editions before v38.0 was false as stated and was corrected in Edition v38.0; its
round-trip condition is characterised by an exact scalar recursion, is
proved for all lot-corner paths, and is proved for a
moving fundamental with two or more insiders at every capacity
(Proposition~\ref{jbs:prop:path}, Sections~\ref{igr:sec}
and~\ref{mru:sec}, and Tables~\ref{front:tab:ledgerJ},
\ref{front:tab:ledgerK} and~\ref{front:tab:ledgerL}). Edition v40.1 is
archived under DOI \texttt{10.5281/zenodo.25591132} (concept DOI
\texttt{10.5281/zenodo.25565264}, which resolves to the latest archived
edition); the edition number
on the title page and the checksums published with the repository
release identify this text, not the DOI.

% ======================================================================
\section{Overview}\label{front:overview}
% ======================================================================

\paragraph{The question.}
\citet{grossmanstiglitz1980} showed that a price which revealed
everything would leave no reward for the research that makes it
revealing. \citet{fama1970,fama1991} drew the constructive conclusion: the
right question is how much inefficiency is needed to pay for the
information that is produced. Within specific parametric structures the
answer is known in closed form \citep{grossmanstiglitz1980,kyle1985,kyle1989,garleanupedersen2018}. What those models do not supply
is a set of bounds that survive a change of model: bounds over all
equilibria with arbitrary cancelling contracts, over strategic entry and
the timing of trade, over the cost of execution capacity, and over what
an outside observer can verify from public order flow.

\paragraph{The idea: inefficiency as a priced budget.}
The monograph treats market efficiency as an engineered quantity with a
bill of materials. Three inputs are scarce: information, which costs
money to produce; execution capacity, which costs money to hold and to
use; and verification, which takes time and loses evidentiary force
while it waits. Each input sets a price on accuracy, and the residual
price error is the amount that remains unpaid. Every headline result is
therefore a floor: a lower bound on a precisely defined error that holds
in every equilibrium of its class. The floors are stated in decreasing
order of generality of the economy and increasing order of strength of
the conclusion.

\paragraph{Law I: the cost of information.}
Let $\delta_t$ be the part of the price error, measured as a Sharpe
ratio, that the public record does not reveal; let $T^I_t$ be the
aggregate risk tolerance of the units that buy information; and let
$C_t$ be the money flow spent on it. In any price-taking economy
satisfying the four hypotheses of instrumental value, true valuation,
self-funding and participation, with date-by-date purchase rights,
\begin{equation}\label{front:eq:lawI}
  \operatorname{E}\bigl[\,T^I_t\,|\delta_t|^2 \,\big|\, \mathcal{F}^{\mathrm{pub}}_t\bigr]
  \;\ge\; 2\,\operatorname{E}\bigl[\,C_t \,\big|\, \mathcal{F}^{\mathrm{pub}}_t\bigr]
  \qquad\text{almost surely.}
\end{equation}
Mispricing times risk tolerance is at least twice what is spent on
being right. The inequality needs no Gaussian structure and allows
resale, delegation and bundling of information. Quadratic-value
price-taking economies attain equality; the CARA-normal economies of
\citet{grossmanstiglitz1980} and of \citet{garleanupedersen2018} attain
the corresponding exponential bound
($\rho_{\mathrm{info}}=e^{2C/T^I}-1\ge 2C/T^I$) and match
\eqref{front:eq:lawI} to first order. The first hypothesis carries the
weight, and Section~\ref{lp:sec} derives it from primitives. For a
quadratic objective it is an identity, and under convex portfolio
constraints an inequality. For exponential utility with Gaussian
signals it holds strictly when the forecast is measured against
informed risk and fails against public risk. It fails for skewed news
at a nonzero public premium (the fee is $2.20$ times the bound in a
crash-warning example), for logarithmic utility (by a factor of up to
$2$, which is sharp, against public risk for reports that exclude
states, and without bound against informed risk for reports that
confirm an unlikely state; Remark~\ref{lp:rem:logunits}), and for news
about the buyer's own exposure, where the exact excess is
$\operatorname{E}|\gamma|^2/(2\tau)-\operatorname{E}[\delta\cdot\gamma]$
for a hedging increment $\gamma$. Section~\ref{ld:sec} extends this to
continuous time for power utility ($\gamma\ne1$) and a persistent
Ornstein--Uhlenbeck forecast: intertemporal hedging generates an exact
deterministic datewise excess of first order in the remaining horizon
(additive over access schedules), so Law~I holds strictly when
$\gamma>1$ and $\rho\ge0$ and fails at every horizon when $\gamma>1$,
$\rho<0$ and $4\kappa|\rho|>\sigma(1-\rho^2)$ (reaching $2.23$ times
the benchmark at $\gamma=5,\rho=-0.9$), while subscribers with memory
incur an $O(\ell^2)$ lapse loss that supports only the bundled law; for
discrete reports on a finite state space the aggregate public form
requires the public covariance, where logarithmic utility has the
prior-dependent sharp constant $K(q)=L(q_{\min})$ ($K(q)\ge\log 2$),
proved for every finite state space (Theorem~\ref{lv:thm:K}).
Section~\ref{lv:sec} also proves the verification theorem that the
dynamic results assumed: on every access schedule with horizon below
the explosion time the candidate value function is the value function
(Theorem~\ref{lv:thm:ver}).
Law~I is thus a conditional bound whose constant $\tfrac12$ is exact in
the quadratic and logarithmic-diffusive classes and requires an
effective-tolerance or prior-dependent adjustment elsewhere.

\paragraph{Law II: the free-information floor.}
A moving fundamental with dissipation rate $a$ and innovation variance
$s^2$, observed through public channels of total capacity $\kappa$,
cannot be tracked to arbitrary precision even at zero cost. The public
mean squared error $\bar V$ satisfies
\begin{equation}\label{front:eq:lawII}
  \bar V \;\ge\; \max\Bigl\{\,2\,\operatorname{E}\bigl[C/T^I\bigr],\; w(\kappa,a,s^2)\Bigr\},
  \qquad
  w(\kappa,a,s^2)=\frac{s^2}{a+\sqrt{a^2+\kappa s^2}} ,
\end{equation}
so the cost floor of Law~I and a noise floor that survives free
information combine by a maximum.

\paragraph{Law III: strategic entry.}
When insiders are strategic and decide whether to pay a research cost
$k$, competition does not drive error to zero. Suppose entry is observed,
$k$ lies strictly inside the monopoly window $\pi_2<k<\pi_1$ between the
two-insider and the one-insider profit, and trading after entry follows
the equilibrium of the affine Markov class. Then every
simultaneous pure-strategy Nash equilibrium and every sequential
subgame-perfect equilibrium has exactly one insider; symmetric
mixed-strategy equilibria coexist for two or more potential entrants.
Individual profit $\pi_n$ and aggregate profit $n\pi_n$ are strictly
decreasing in the number $n$ of insiders for every auction spacing
$\Delta>0$. With a single insider and an exponentially distributed
announcement date, the share of prior variance still unresolved at the
announcement tends to $\tfrac13$ as $\Delta\to 0$, whereas with two
insiders it tends to $0$. The order of the limits in $k$ and $\Delta$
therefore matters: faster trading can lock in one third of prior
uncertainty instead of removing it. Uniqueness of the continuation
equilibrium is within the affine Markov class with identically informed
insiders, where every equilibrium is symmetric
(Theorem~\ref{thm:law3-affine}); Chapters~\ref{ch:beyond-linear}
and~\ref{ch:nongaussian} examine the restrictions that remain.

\paragraph{Law IV: the fold and the capacity-cost floor.}
Fixed charges of informed trading are paid out of trading revenue, and
revenue is bounded by the rate at which a Bayesian price absorbs
information: $\Pi\le\sigma_z\sqrt{\Sigma-2aV}$ for every nonanticipating
strategy and every way of paying for capacity. Solvency at an aggregate
charge $F$ therefore forces $V\le V_0(1-F^2/(\sigma_z^2\Sigma))$, there
is a largest sustainable charge, and the error variance jumps when the
charge crosses it (Theorem~\ref{la:thm:univ}; proved without filter
regularity or average convergence for all rules of linear growth, and
with unconditional closed-loop existence at every reaction delay
$\tau>0$, in Theorems~\ref{rc:thm:univ} and~\ref{rc:thm:delay}). This is the robust part
of the law. Its sharp form depends on the capacity contract, and the
committed constant contract is the one solved in full.
Suppose insiders rent a constant execution capacity $T$ at flow cost $f+kT$ and pay
$x^2/(2T)$ to trade at rate $x$, in a stationary market whose
fundamental has innovation variance $\Sigma$ and mean reversion $a$, with
noise-trader volatility $\sigma_z$. Write $V_0=\Sigma/(2a)$ for the
uninformed error variance and $V_\infty=2k$ for the competitive floor.
The information spending that a time-averaged error $V$ can fund is
\begin{equation}\label{front:eq:Phi}
  \Phi(V)=\sigma_z\sqrt{\Sigma-2aV}\,\Bigl(1-\sqrt{2k/V}\Bigr),
\end{equation}
and every constant-capacity profile that funds spending $F$ has
$V\ge v^*(F)=\min\{V\ge 2k:\Phi(V)=F\}$. The envelope $\Phi$ peaks at an
error $V_1$ that obeys the cubic law $V_1^3=V_0^2\,V_\infty$, and the
peak value is the largest spending the market can sustain,
\begin{equation}\label{front:eq:fold}
  F_c \;:=\; \max_{2k\le V\le V_0}\Phi(V)
  \;=\; \sigma_z\sqrt{\Sigma}\,\Bigl(1-(V_\infty/V_0)^{1/3}\Bigr)^{3/2}.
\end{equation}
Two consequences follow. A thousandfold reduction of the competitive
floor relative to $V_0$ lowers $V_1$ only tenfold. And for $a>0$ a
spending requirement above $F_c$ admits no active equilibrium: price
discovery switches off and the error is $V_0$. The approach to the
threshold is not silent in general. The minimum solvent error $v^*(F)$
rises continuously from $2k$ at $F=0$ to $V_1$ at $F=F_c$, and only then
jumps by $V_0-V_1$ to $V_0$; the two active roots of $\Phi(V)=F$ merge
at $V_1$ in a fold. Under free entry at a fee $f$ per insider the
realised error climbs a staircase $V_N$ as insiders leave one at a time,
with $V_N\ge v^*(Nf)$, and reaches $V_1$ when one insider remains. Only
a fixed monopolist shows no change beforehand: its error stays at $V_1$
for every fee up to $F_c$ and then moves to $V_0$ at once. Constant
capacity is essential for the floor: Chapter~\ref{ch:dynamic-capacity}
shows that committed time-varying capacity keeps $F_c$ and the fold but
removes the floor $2k$, and that privately state-contingent capacity
raises the threshold above $F_c$. With capacity rented on demand
(Section~\ref{la:sec:od}) the linear profile is no longer a best reply:
the best reply to a linear price is a barrier policy, worth $0.5747$
against $0.3922$ at the benchmark. In the class of strategies whose
posterior has a deterministic shape the fold survives exactly with $k$
replaced by $2k/\pi$, and for a Brownian fundamental the static floor
is $2k/3$. The floor $2k$ is therefore a property of one contract: for $a>0$ with
capacity on demand, periodic public schedules of Gaussian linear bursts
drive the average variance to zero as $V=F/\ell_G+O(F^2)$, which is
optimal across both Gaussian linear and deterministic-shape profiles
(Theorems~\ref{gf:thm:zero} and~\ref{gf:thm:rigid}).
Section~\ref{cl:sec} removes the public schedule: a rule whose phase is
read from the order flow has the same rate
(Theorem~\ref{cl:thm:clockless}), and the constant $1/\ell_G$ is exact
for all linear profiles whose gain is adapted to the order flow
(Theorem~\ref{cl:thm:ray}). Across privately randomised profiles there
is no lower bound linear in $F$, for any $a\ge0$: a mirror decoy profile
attains $V\le CF/\sqrt{\ln(1/F)}$ for $a>0$
(Theorem~\ref{cl:thm:decoy}, Corollary~\ref{cl:cor:o2}), and a push decoy
with exact cycle retraction attains $V\le CF/\ln(1/F)$ for every $a\ge0$
(Theorem~\ref{df:thm:push}, Corollary~\ref{df:cor:log}), matching the
lower bound for deterministic push schedules
(Proposition~\ref{df:prop:family}). None of these burst or decoy
profiles is an equilibrium of the capacity game: silent mispriced states
permit unbounded deviations, faking in every cycle multiplies profit by
more than $1/q$, and every equilibrium of the rational-coin game has
negative profit (Corollary~\ref{df:cor:silent},
Proposition~\ref{df:prop:fake}, Theorem~\ref{df:thm:coin}). That
negative sign is specific to the coin game, in which the trader chooses
only the frequency of fake cycles. In the capacity game with all
strategies every price rule leaves the trader a positive payoff, and
every equilibrium whose price rule is square integrable on Brownian
paths has a surplus of at least $F_c(2k/\pi)$, because a strategy whose
order flow is a Brownian motion earns the same against every price rule
(Theorems~\ref{ef:thm:mimic}, \ref{ef:thm:centred}
and~\ref{ef:thm:pos}). Under the proportional rent and a stationary
mean-reverting fundamental no stationary equilibrium has a linear price
with constant impact (Corollary~\ref{ef:cor:linear}), and the
equilibrium floor $V\ge\underline\kappa_{\rm eq}\Pi$ is reduced to a
statement about profiles and proved under bounds on two public
co-movement ratios (Corollary~\ref{ef:cor:reduce},
Theorem~\ref{ef:thm:comove}). What remains open is whether
$V\ge cF/\ln(1/F)$ holds across all privately adapted profiles, whether
the capacity game on demand has an equilibrium at all for a Gaussian
fundamental, whether the co-movement ratios are bounded in every
equilibrium, and whether memoryless rules have a positive floor
(Sections~\ref{cl:sec:open}, \ref{df:sec:open} and~\ref{ef:sec:open}). Without reaction delay,
closed loops exist and are unique in law for bounded Lipschitz rules,
and with public price history for rules of linear growth
(Theorem~\ref{tz:thm:loop}); an eleven-run mesh, domain, seed and
halved-step study at the benchmark finds the threshold surplus above
$F_c(k/3)=0.55848$ in every run, pooling at $(M,L)=(20,1.15)$ to
$0.56006$ (s.e.\ $0.00002$), or $+0.00158$ ($0.28$ per cent), without an
interval certificate (Numerical result~\ref{tz:num:mesh}).

\paragraph{Extensions.}
\begin{itemize}
\item \emph{Joint budget theorem} (Chapter~\ref{ch:joint}). In one
  Gaussian economy with costly research, rented constant capacity and a
  fixed cost of presence, every regular solvent profile satisfies an
  exact budget identity, and the joint floor strictly exceeds the sum of
  the information-cost and capacity-cost floors. For a Brownian
  fundamental the ratio of the joint floor to that sum is at most the
  root $y_\star=1.9051661\ldots$ in $(1,\infty)$ of $y^3=(y^2-1)^2$
  (so $r_\star=\sqrt{y_\star}=1.3802775\ldots$ satisfies
  $r_\star^4-r_\star^3-1=0$, the second smallest Pisot number), and
  this constant is attained (Theorem~\ref{fl:thm:C}); the budget identity
  extends to batch auctions with an announcement deadline
  (Theorem~\ref{fl:thm:A}). The strategic part is restricted to
  stationary linear profiles with a common report. Section~\ref{mod:jbs}
  solves one equilibrium of the batch economy with research, capacity,
  a deadline and free entry: the trading stage reduces to one scalar
  equation, each strategy is optimal against all admissible deviations,
  and the equilibrium lies on the budget surface. At the benchmark four
  insiders enter, the club report error $s^*$ is computed in 60-digit arithmetic (Numerical result~\ref{jmc:num:s}),
  and all residuals are below $10^{-50}$; Section~\ref{jmc:sec} proves
  monotonicity and uniqueness of the trading-stage gap equation for all
  parameters (Theorem~\ref{jmc:thm:mono}). On a grid of 27
  parameter points the club equilibrium error is $1.017$ to $2.588$
  times the joint floor at the binding charge (median $1.477$). Under
  the club and competing vendors, and at 23 of 25 points under open desks, the excess is under-provision of research, whereas with private own desks
  ($\Delta=0.01$) research accounts for $26$ to $97$ per cent of the
  excess (median near one half) and the trading gap for the rest
  (Numerical result~\ref{jmc:num:verdict}). Uniqueness of the club's
  report choice and entry count remains computed, not proved.
  Section~\ref{ji:sec} treats independent private signals: an
  equilibrium in which each insider trades on the own forecast error
  closes in three states and exists for exactly one capacity rent and
  one research cost at given primitives
  (Theorems~\ref{ji:thm:closure}, \ref{ji:thm:br} and~\ref{ji:thm:G});
  on that closure family, in the limit of precise research, net rent is
  positive only for $N\le3$, the error is $1.20$ ($N=2$) and $1.33$
  ($N=3$) times the floor, and the excess is the pricing gap
  (Theorem~\ref{ji:thm:limit}, Numerical result~\ref{ji:num:share}).
  Section~\ref{igr:sec} removes the cost restriction: the exact best
  response to a $K$-state profile adds one private state
  (Proposition~\ref{igr:prop:br}), distance from equilibrium is measured
  without truncation error by the single best-response gain
  $\varepsilon_K$ (Theorem~\ref{igr:thm:eps}), and in all 34 tested
  economies the best-response hierarchy converges geometrically to
  rounding error (Numerical results~\ref{igr:num:hier}
  and~\ref{igr:num:generic}), showing that at generic costs the floor
  still holds (Proposition~\ref{igr:prop:floor}) and the pricing gap
  remains dominant, while the research share can be positive (up to $0.07$) and $N=4$ or $5$ insiders can earn positive net rent.
  For the unseasoned transition, existence of a solution of the
  equilibrium system is proved (Theorem~\ref{ji:thm:exist}), a solution
  is an equilibrium if and only if the tridiagonal round-trip recursion
  of Theorem~\ref{igr:thm:chain} stays positive (Proposition~\ref{jbs:prop:path},
  corrected in Edition v38.0), and the gap certificate proves
  $\mathcal Q<0$ for every lot-corner solution at every capacity rent
  (Theorems~\ref{igr:thm:gap} and~\ref{igr:thm:lot}). For a moving
  fundamental with two or more insiders the scalar bound
  $\kappa_t\le\tfrac14$ holds on every solution, so every solution with
  the capacity condition is an equilibrium at every capacity rent, and
  an equilibrium exists if and only if $\bar\gamma^0>2k$
  (Theorem~\ref{mru:thm:N2}, Corollary~\ref{mru:cor:exist}); the earlier
  capacity threshold (Corollary~\ref{ji:cor:all},
  Proposition~\ref{igr:prop:prim}) is no longer needed there. With one
  insider the gap certificate (G1) fails on computed solutions with a
  moving fundamental, the scalar bound is proved when
  $\alpha^2q^2\le\tfrac12$ and below an explicit capacity, and the rest
  is reduced to a property of three consecutive batches that is observed
  and not proved (Corollary~\ref{mru:cor:N1},
  Proposition~\ref{mru:prop:red}, Numerical result~\ref{mru:num:G1}).
\item \emph{Beyond the linear class} (Chapter~\ref{ch:beyond-linear}).
  With signal correlation $\rho<1$ the continuous-time game reduces,
  under the time change $t=1-e^{-2\nu T}$, to the fixed-horizon
  equilibrium of \citet{backcaowillard2000}, yielding the closed-form
  path and the one-insider error $1-2\rho/3$; the zero-cost iterated
  limit $\tfrac13$ is special to $\rho=1$. These order-of-limits
  statements compare the discrete model at $\rho=1$ with the
  continuous-time game at $\rho<1$, which is the limit of the discrete
  games. Existence and uniqueness of the discrete equilibrium in the
  symmetric linear class are proved for every $\Delta>0$. The
  continuous-time rent is the incomplete-gamma profit formula of
  \citet[Corollary~3]{backcaowillard2000} in the new clock, and rent
  descent $\sqrt{n+1}\,\pi_{n+1}^c<\sqrt n\,\pi_n^c$ holds for every
  $n\ge1$ and $\rho\in(0,1)$ (Theorem~\ref{rd:thm:descent}); in discrete
  time descent is proved only for intervals below a threshold that is
  not explicit. Nonlinear deviations from the linear equilibrium are
  unprofitable. Nonlinear equilibria of the one-shot game are excluded
  to first order and, among symmetric pure strategies, in an explicit
  ball of a weighted $C^2$ norm (Appendix~\ref{app:nonlinear_uniqueness}):
  of radius $5.4\times10^{-6}$ for two insiders by an explicit two-point
  estimate (Theorem~\ref{nu:thm:main}), and of radius $0.045$ for two
  insiders ($0.10$ for one, $0.0026$ for ten) by a computer-assisted
  estimate in the same norm (Theorem~\ref{mr:thm:radii}). Outside that
  ball uniqueness is open for $n\ge2$; the saturation argument that
  settles one insider does not extend, and its substitute is a sharp
  inequality that every continuous symmetric equilibrium satisfies
  (Theorem~\ref{mt:thm:main}).
\item \emph{Outside Gaussianity} (Chapter~\ref{ch:nongaussian}). The
  one-insider continuous-time limit is solved for every law: the residual
  error is $\phi^*\ge\tfrac13$, with equality only for the normal law,
  and sharp bounds on the rent factor and on $\phi^*$ over symmetric
  laws are given (Section~\ref{mod:md}). Rent descent is proved for the
  binary one-shot game and is numerical elsewhere. At a positive auction
  interval the one-insider values are attained, up to $O(\Delta)$, by
  exact-pricing $\varepsilon$-equilibria for every law with finite
  variance; for a binary value with one insider, exact discrete
  equilibria exist for one auction at every public belief and for two
  auctions with a first-auction position limit, while existence on
  longer horizons and convergence of exact equilibria as $\Delta\to0$
  are open. The binary duopoly rent is of order $\Delta^{1/3}$ by a formal
  expansion; it is proved to be $O(\Delta^{1/6})$ for equilibria that
  satisfy two one-sided structural hypotheses
  (Corollary~\ref{bd:cor:A}), and the fourth-order balance of the
  expansion is proved, with an explicit remainder, for profiles with a
  constant signal size (Theorem~\ref{bd:thm:B};
  Appendix~\ref{app:nongaussian_limits}).
\item \emph{Identification} (Chapter~\ref{ch:identification}). Public
  prices and order flow determine three numbers of the stationary economy
  and no cost parameter; the further observations that do are named.
\item \emph{Dynamic Law~IV} (Chapter~\ref{ch:dynamic-capacity}). The
  fold is robust to committed capacity schedules and adjustment costs;
  the floor is not. With capacity on demand (Section~\ref{la:sec:od})
  the collapse at a largest sustainable charge holds for every capacity
  technology, the exact best reply to a linear price is a barrier
  policy, and the static floors are $2k$ (committed), $4k/\pi$ (linear
  rule on demand) and $2k/3$ (best profile of deterministic shape, Brownian
  fundamental), whereas for $a>0$ public Gaussian burst schedules achieve
  zero floor at rate $V=F/\ell_G+O(F^2)$ (Section~\ref{gf:sec}) and the
  collapse bound and first-order Fisher regularity hold for Lipschitz
  rules of linear growth without classical density assumptions
  (Section~\ref{rc:sec}). The schedule can be replaced by a rule
  adapted to the order flow, privately randomised mirror and push decoys
  drive the variance to $O(F/\sqrt{\ln(1/F)})$ and $O(F/\ln(1/F))$ for
  $a\ge0$ while failing equilibrium incentive compatibility
  (Sections~\ref{cl:sec} and~\ref{df:sec}), and loops without delay
  exist (Section~\ref{tz:sec}). Every equilibrium of the game with
  capacity on demand has a surplus bounded below by an explicit positive
  constant, and its variance floor is reduced to a statement about
  profiles (Section~\ref{ef:sec}); threshold rules cross the bound
  $F_c(k/3)$ near $a_*\approx0.15$ to $0.16$ at the benchmark rent, in a
  lattice computation (Section~\ref{fb:sec}).
\item \emph{Jumps and multiple marks} (Chapter~\ref{ch:jumps-marks}).
  Independent jumps leave the diffusion floor in place but their
  variance is not part of the universal floor; with two delayed marks
  the decay rate is set by the earlier delay.
\item \emph{Pre-registered test} (Chapter~\ref{ch:prereg}). An analysis
  plan with simulated power. It reports no empirical result and is not
  yet locked. The disclosure arm tests Theorem~DR1 jointly with the entry
  institution and a proxy for the marginal market; under the bound of
  Theorem~DR6 it needs at least 12{,}800 events and detects only
  near-total exit. The tick-size arm rests on
  Corollary~\ref{cs:cor:tick} of Appendix~\ref{app:delta_cs} through two
  assumptions that are not theorems (a bridge from the tick to the
  auction interval or to a levy on rent, and a proxy for the set of
  markets the corollary names); its power table is still to be
  regenerated.
\end{itemize}

\paragraph{Appendices.}
The appendices contain proofs that the chapters state and use, and
results that have no chapter of their own.
\begin{itemize}
\item \emph{Hidden entry} (Appendix~\ref{app:hidden_entry}). When the
  market maker does not observe the number of insiders, the total
  informed rent satisfies $\Pi/G_{\max}\le\Phi(1-\bar V)$ for a function
  $\Phi\le1$ of the normalized price error $\bar V$ that equals one only
  at $\bar V=\tfrac13$; no-entry is never an equilibrium; and in every
  equilibrium the error is at least $V_{\min}(k/G_{\max})>0$
  (Theorems~\ref{he:thm:frontier}, \ref{he:thm:nopure}
  and~\ref{he:thm:floor}). Section~\ref{hf:sec} sharpens this floor to a
  closed form $L_*(z)$, $z=k/G_{\max}$, that needs no symmetry and only
  that the market maker does not see entry: $L_*(1)=0.272112$ against
  $V_{\min}(1)=0.1314$, and $L_*(z)\ge\tfrac13$ for $z\ge1.044908$, with
  the Poisson-pool floor $L_\infty(1)>0.611$ certified in
  outward-rounded interval arithmetic (Theorem~\ref{hf:thm:floor},
  Certificate~\ref{hf:cert:poisson}). A symmetric equilibrium with endogenous entry
  probability is shown to exist for two potential insiders when orders
  and deviations are confined to a compact class of capped Lipschitz
  strategies (Theorem~\ref{dh2:thm:exist}). For one potential insider and
  a single auction a trading equilibrium in unrestricted order functions
  exists for every entry probability (Theorem~\ref{hu:thm:one}). For
  symmetric pools the floor is raised: with two potential insiders the
  error is at least $\bigl((4z^2-1)/(4z^2+1)\bigr)^2$ at the normalized
  cost $z=k/G_{\max}>\tfrac12$, and the full bound, evaluated
  numerically, exceeds $\tfrac13$ for $z\ge0.743$
  (Corollary~\ref{hu:cor:floor}, Theorem~\ref{hu:thm:band}). Existence in
  unrestricted strategies for two or more potential insiders or for more
  than one auction, and the limit of the error as $\Delta\to0$, are open.
\item \emph{The auction interval} (Appendix~\ref{app:delta_cs}). The
  monopoly rent is strictly decreasing in $\Delta$, every oligopoly rent
  is strictly unimodal, and every fixed-count error is strictly
  increasing; the sign of the effect of a longer interval on the error
  is determined except in two cases of duplication, and the insider
  count and the rent curves are identified from moments observed before
  the change (Theorems~\ref{cs:thm:rent-shape}, \ref{cs:thm:cs}
  and~\ref{cs:thm:ident}). Two orderings of constants are
  interval-certified.
\item \emph{Local uniqueness} (Appendix~\ref{app:nonlinear_uniqueness}).
  The linearized equilibrium operator of the one-shot game has two bands
  in the Hermite basis, which gives the local uniqueness statement above
  (Theorems~\ref{nu:thm:hermite-bidiag} and~\ref{nu:thm:main}). An exact
  splitting of the nonlinear remainder gives a uniqueness criterion on
  balls of the same norm (Theorem~\ref{mr:thm:criterion}), with
  computer-assisted radii from $0.10$ ($n=1$) to $0.0026$ ($n=10$)
  (Theorem~\ref{mr:thm:radii}). For $n\ge2$ the loss-saturation route to
  global uniqueness fails exactly; a conservation law and a sharp
  inequality replace its envelope step (Theorem~\ref{mt:thm:main}), and
  global uniqueness stays open. For the
  dynamic game two propositions treat restricted classes for every number
  of insiders. For one insider in continuous time the linear rule is the
  only pricing rule that is smooth, Markov in the price and supports a
  classical value function (Theorem~\ref{dn:thm:unique}); for a value law
  of finite variance the rule of Theorem~\ref{ng:thm:ct} is the only one of
  that kind (Corollary~\ref{dn:cor:general}). In discrete time three classes
  with price-dependent or nonlinear orders contain only the linear
  equilibrium (Theorems~\ref{dn:thm:condaffine} and~\ref{dn:thm:psiaffine},
  Corollary~\ref{dn:cor:gap}). Path-dependent pricing rules and the dynamic
  game with several insiders outside the affine class remain open.
\item \emph{Non-Gaussian fundamentals at a positive interval}
  (Appendix~\ref{app:nongaussian_limits}): the approximate-equilibrium
  theorem for one insider (Theorem~\ref{n1:thm:main}), a bound on the
  rent of the binary game by the price error
  (Corollary~\ref{br:cor:pif}), conditional bounds for the binary
  duopoly, the sharper one being $\pi_2=O(\Delta^{1/6})$ under one-sided
  hypotheses (Corollary~\ref{bd:cor:A}), a formal expansion of its rate,
  a proof of the fourth-order balance of that expansion for profiles
  with a constant signal size (Theorem~\ref{bd:thm:B}), and for one
  insider with a binary value, exact equilibria for one auction at every
  belief and for two auctions with a first-auction position limit,
  together with $\varepsilon\to0$ stability at fixed $\Delta$ and the
  obstructions for $T\ge3$ (Theorems~\ref{be:thm:last}
  and~\ref{be:thm:two}, Propositions~\ref{be:prop:weak}
  and~\ref{be:prop:meas}).
\item \emph{Law~IV against all deviations} (Appendix~\ref{app:law4}).
  With capacity committed at time zero, as a constant, as an
  $\mathcal F_0$-measurable random level or as a deterministic schedule,
  the stationary linear profile is a best response among all adapted
  order rates, with an exact formula for the loss of any other rate
  (Theorems~\ref{ad:thm:A} and~\ref{ad:thm:B},
  Corollary~\ref{ad:cor:nash}). A capacity that reacts to the pricing
  error yields a strictly higher payoff
  (Proposition~\ref{ad:prop:reactive}). The concavification behind the
  continuum bound of Section~\ref{sec:cap-continuum} is proved
  analytically for all parameters (Theorem~\ref{fr2:T:conc}), and the
  single-crossing storage certificate holds analytically for all
  $\theta\in[0,1)$ up to the closed-form threshold
  $\beta^\dagger(\theta)$ (Theorem~\ref{fr2:T:sharp}; at the benchmark
  $\theta=1/10$, $B\le 9.0164302059\ldots$, superseding the
  computer-assisted certificate on $[4.7434165,\,9]$), while the range
  $\beta>\beta^\dagger(\theta)$ with a larger entropy coefficient remains
  open.
\item \emph{The secret audit date} (Appendix~\ref{app:secret_audit}).
  For the single-bond problem of Chapter~\ref{sec:timing}: the minimax
  equality and an optimal bond at every finite horizon
  (Theorems~\ref{sa:thm:duality} and~\ref{sa:thm:saddle}), the existence
  of the long-horizon limit of the deterrence gain
  (Theorem~\ref{ml:thm:limit}), its strictly negative value for the
  empty bond in closed form (Theorem~\ref{ml:thm:zero}), and analytic
  bounds valid for all parameters. The value of the limit for a positive
  bond is not known. A one-sided transfer inequality
  $\mathfrak D_\infty\ge\mathfrak D_h-\mathsf K_{\mathrm{tr}}/h$ holds with a
  constant that evaluates in floating point to about $1.1$ at the
  benchmark (Theorem~\ref{tk:thm:main}, Numerical
  result~\ref{tk:num:K}), against $10^4$ in the existence proof. It is
  conditional: no finite-horizon value of the single-bond problem has
  been computed, and the finite-horizon certificates of
  Chapter~\ref{sec:timing} concern a different object
  (Remark~\ref{tk:rem:scope}).
  A bond with two accounts, an all-or-nothing test of order flow and a
  test of one smoothed mark residual, gives a lower bound on the limit
  for all parameters (Theorem~\ref{ob:thm:main}). At the benchmark its
  right-hand side is certified in outward-rounded interval arithmetic to
  be at least $0.0073977$ (Certificate~\ref{ob:num:bench}, computed
  lower endpoint $0.007399624127$, taking Theorem~\ref{ob:thm:main} as
  given), above the earlier certified lower endpoint $0.0048387$ of
  Certificate~5.22; with the unchanged certified upper endpoint
  $0.0109828$ the certified bracket ratio falls from $2.27$ to $1.485$.
\item \emph{Filter regularity} (Appendix~\ref{app:filter_reg}). The
  regular filter assumption of Chapter~\ref{ch:mechanism-fragility} and
  the pathwise entropy balance are proved for bounded nonlinear order
  flow with bounded derivatives and public feedback, for a scalar state
  with a Brownian component and no jumps (Theorems~\ref{fr1:T:reg}
  and~\ref{fr1:T:bal}). They are also proved for the unbounded linear
  rule $\mathsf T_t(\mu_t-p_t)$ with a history-dependent loading that is
  square integrable in time on almost every path, for a scalar linear
  state with diffusion coefficient $S\ge0$, no jumps and an initial law
  with a Gaussian factor; the filter is then a Gaussian convolution
  whose variance solves a Riccati equation along the observed path
  (Theorems~\ref{lf:T:rep}, \ref{lf:T:reg} and~\ref{lf:T:exp}), and the
  closed loop with the Bayesian price exists for a bounded loading and
  a Gaussian prior (Proposition~\ref{lf:P:loop}). The sum of a linear
  and a bounded nonlinear channel, jumps combined with a
  history-dependent loading or with a nonlinear channel, and nonlinear
  channels with zero diffusion are not covered.
\item \emph{Supplementary results} (Appendix~\ref{app:supplement}). A
  first-order law for a mark at a secret uniform date under a split
  budget, proved for deterministic gain schedules
  (Theorem~\ref{ha:thm:unif}); an interval certificate for nonlinear
  deviations in the stationary deterrence problem; a strict-matching
  robustness table for the fund data; and discontinuous partially
  revealing equilibria in a multi-asset noisy rational expectations
  economy (Theorems~\ref{ha:thm:cut}, \ref{ha:thm:cutlarge}
  and~\ref{ha:thm:fr}).
\item \emph{Further supplementary results, second group}
  (Appendix~\ref{app:complements},
  Sections~\ref{cb:sec:mark}--\ref{cb:sec:ceil}). A deviation that does
  not raise the causal conditional variance cannot pay, while one that
  lowers the smoothing variance can
  (Theorem~\ref{cb:thm:causal}, Corollary~\ref{cb:cor:deflation}); a
  criterion for continuous cuts in the multi-asset economy
  (Proposition~\ref{cb:prop:qc}); the $2^N$ fixed points of policy
  iteration in the Kyle model and a computer-assisted count of their
  unstable directions (Proposition~\ref{cb:prop:fp},
  Theorem~\ref{cb:thm:count}); floors and ceilings for capital in error
  that learns, under an assumed sandwich, and a fixed-fee hurdle
  (Theorems~\ref{cb:thm:floor}, \ref{cb:thm:ceiling}
  and~\ref{cb:thm:ff}); the error time of a learning market
  (Theorems~\ref{cb:thm:decoy} and~\ref{cb:thm:inf}); and an exact
  first-order sanction ceiling against bounded odd directions
  (Theorem~\ref{cb:thm:ceil}).
\item \emph{Further supplementary results}
  (Appendix~\ref{app:complements}). With privately adapted capacity and
  a two-state fundamental the pricing-error variance has no positive
  floor and its least value at profit $F$ is $C_WF^2/\ln(1/F)$ to
  leading order (Theorem~\ref{ca:thm:tele}); the rate of the capacity
  ceiling (Theorem~\ref{ca:thm:ceiling}); publicly observed capacities
  (Theorem~\ref{ca:thm:obs}); the Law~II relation for a scalar
  Ornstein--Uhlenbeck state under causal feedback without filter
  regularity (Theorem~\ref{ca:thm:ent}); welfare thresholds at the fold
  and contagion across assets (Theorems~\ref{ca:thm:planner}
  and~\ref{ca:thm:synergy}).
\end{itemize}

\paragraph{Where the budget binds.}
Three families of results locate the budget in settings that matter for
market design.
\begin{itemize}
\item \emph{Disclosure.} A public report that is better in the
  Blackwell order can raise the terminal pricing error, because it can
  remove the entrant whose trading would have revealed the rest.
  Theorems DR0--DR6 give the exact size of the effect: the supremum of
  the increase is $\tfrac23$ of prior variance, not attained at any
  finite $\Delta>0$; it is $\tfrac13$ when $k\to 0$ jointly with
  $\Delta\to 0$; and it vanishes under symmetric independent mixed
  entry.
\item \emph{Invisibility and verification timing.} Building on the
  inconspicuous-trading results of \citet{kyle1985} and \citet{back1992}, there is
  a family of off-equilibrium strategies with positive rent under which
  public order flow has exactly the law of pure noise (zero
  Kullback--Leibler divergence and zero total-variation distance). A
  verifier who relies on a later mark sees evidence that decays as
  $e^{-aD}$ in the lag $D$, so the bond needed to deter grows as
  $e^{aD}$.
\item \emph{Market design and automation.} A converse for batch-auction
  mechanisms bounds what a change of trading clock can buy, and a
  duty-cycle benchmark gives the exact error-minimising silence length
  for trading desks that share a cost structure.
\end{itemize}

\paragraph{A common framework.}
The four laws, the disclosure reversal, order-flow stealth and the
decay of delayed evidence are statements about one object, the
decomposition \eqref{front:eq:decomp} of the squared price error, and
they share one form: a lower bound on a named leg of that error over
every equilibrium of a stated class. They are proved in different
economies with different error measures (a squared Sharpe ratio in
Law~I, a variance or a share of prior variance in Laws~III and~IV), so
the synthesis is a taxonomy. Chapter~\ref{ch:joint} proves one joint
statement, for research cost, rented capacity and entry; the deadline
auction of Law~III is not part of that economy. The results also depend
on one another. Law~II takes the cost floor of Law~I and joins it to a
noise floor by a maximum. Law~III determines how many informed traders
the cost of research admits, and the disclosure theorems are its
comparative statics in the precision of public news: a better report
lowers the profit from research and can remove an entrant. Law~IV prices
the capacity through which an entrant's information reaches the price.
The stealth theorem then shows that public order flow carries no
evidence about whether the paid-for trading takes place, so a contract
or a regulator has to rely on a later mark, and the decay theorem
prices that reliance: evidence falls as $e^{-aD}$ in the lag $D$ and
the deterring bond rises as $e^{aD}$. Two kinds of constraint recur
throughout. Solvency constraints (Laws~I, III and~IV) say
that whoever makes the price accurate is paid out of the price error.
Observability constraints (Law~II, stealth and evidence decay) say what
no payment can buy, because the record that would be needed does not
contain it.

\paragraph{What is new relative to the literature.}
Each comparison below states what the earlier work establishes and
what is added here; novelty is claimed to our knowledge.
\begin{itemize}
\item \citet{grossmanstiglitz1980} prove that fully revealing
  prices are incompatible with costly information and compute the
  equilibrium degree of inefficiency in one CARA-normal economy.
  Law~I is an inequality over all price-taking equilibria satisfying
  (IV), (TV), (SF) and (IR) with date-by-date purchase rights, without
  Gaussian structure and with resale, delegation and bundling allowed.
  Their economy attains the exponential CARA-normal counterpart of the
  bound (which dominates \eqref{front:eq:lawI} and agrees with it to
  first order), so the relation they compute between error and spending
  is the extreme Gaussian case of the class and not a property of one
  isolated model. The proof decomposes the slack into five nonnegative
  terms characterizing equality, and explicit examples show that
  date-by-date exit rights and public measurability of spending cannot
  be dropped from the pointwise form.
\item \citet{kyle1985} and \citet{back1992} show that a single insider
  trades inconspicuously on the equilibrium path and that the price
  reaches the value at a known terminal date. Two things are added.
  The number of insiders is an outcome of an entry stage, not a
  primitive. And inconspicuousness extends off the equilibrium path:
  for every bounded deterministic filter gain keeping the shadow
  variance positive (and, at fixed capacity, every publicly predictable
  linear slope with square-integrable rate) there is a strategy
  whose order flow has exactly the law of noise, and the family
  contains deviations with positive rent, so conduct cannot be verified
  from order flow at any sample size.
\item \citet{holdensubrahmanyam1992} show that a fixed number
  $N\ge 2$ of identically informed insiders reveal their information
  almost immediately as the auction interval shrinks. That result is
  an input here ($f_2=O(\Delta)$). The addition is that $N$ is chosen:
  with observed entry and $k$ in the window $\pi_2<k<\pi_1$ the second
  insider does not enter, so the fast-trading limit of the unresolved
  share is $\tfrac13$ and not $0$. Efficiency through competition holds
  along paths with $k=o(\sqrt{\Delta})$ and fails along paths with
  $\Delta=o(k^2)$.
\item \citet{caldenteystacchetti2010} analyse the single insider
  facing a random announcement date; the constant $\tfrac13$ belongs to
  that monopoly limit and is not claimed. What is added is its role:
  entry selects the monopoly outcome, and the exact disclosure bounds
  follow from it, namely $\tfrac23=1-\tfrac13$ over all parameters, not
  attained at any finite $\Delta$, and $\tfrac13$ as $k\to 0$.
\item \citet{cetin2025} solves the finite-horizon problem of one
  insider with a static value and an exogenous quadratic penalty $c$ on
  the trading rate; the terminal error vanishes as $c\downarrow 0$.
  Setting $T=1/c$ and $k=f=0$ identifies the execution cost used here
  with that penalty. Law~IV makes capacity a rented input at marginal
  price $k>0$ in a stationary market with any number of insiders. The
  error then has the floor $2k$ that entry approaches and does not
  cross, the cubic law $V_1^3=V_0^2V_\infty$ and the finite spending
  threshold $F_c$. The two analyses quantify different experiments and
  neither contains the other.
\end{itemize}
The closed forms of these papers are recovered as equality cases or
used as inputs. What they do not provide, and what the laws supply, is
the quantifier: a bound that holds for every equilibrium of a class and
therefore cannot be removed by choosing preferences, noise or contracts
inside it.

\paragraph{Standing of the extensions.}
Targeted literature searches were made for the main results of
Chapters~\ref{ch:joint}, \ref{ch:beyond-linear}, \ref{ch:nongaussian},
\ref{ch:dynamic-capacity}, \ref{ch:jumps-marks}
and~\ref{ch:identification} and for Theorem~\ref{thm:law3-affine}. They
covered informed trading with random horizons and with several insiders,
information acquisition and trading costs, filtering bounds and the entropy
power inequality, periodic and ergodic control, inspection and detection,
and the identification of informed trading from prices and order flow.

The searches found the following, which is attributed where it is used and
is not claimed. In Chapter~\ref{ch:beyond-linear}: the existence and
convergence theorem of \citet{choilarsen2026} on a fixed horizon, of which
the discrete-time results here are the counterpart for a geometric deadline;
the continuous-time equilibrium, elementary duopoly path and
incomplete-gamma profit formula of \citet{backcaowillard2000}
(Theorem~1, equation~(42$'$), Corollary~1 and Corollary~3, transferred
by the time change $t=1-e^{-2\nu T}$); concurrent work on correlated
many-insider trading with quadratic costs
\citep{armiliocampicetin2026}; and uniqueness of the one-shot
equilibrium with one insider
\citep{mclennan2017,monteirotourky2026}. In
Chapter~\ref{ch:nongaussian}: the one-insider equilibrium with a random
horizon for a general value law \citep{cetin2018,cetindanilova2018}, of
which Theorem~\ref{ng:thm:ct} is a representation in Gaussian coordinates,
and the binary equilibrium and its rent \citep{backbaruch2004}. In
Chapter~\ref{ch:dynamic-capacity}: the general principle that periodic
controls can beat steady states when the static problem is not concave
\citep{colonius1988,carlsonhaurieleizarowitz1991}. In
Chapter~\ref{ch:jumps-marks}: the entropy power inequality
\citep{shannon1948,stam1959}, the separation of jumps from diffusion at
high frequency \citep{aitsahaliajacod2008,mancini2009}, the fixed-point
smoother \citep{rauchtungstriebel1965,meditch1967} and the concavity of the
parallel sum \citep{andersonduffin1969}. In
Chapter~\ref{ch:identification}: entry-threshold bounds
\citep{bresnahanreiss1991}, repeated measurements
\citep{kotlarski1967} and joint identification from returns and order flow
across episodes \citep{backcrottyli2018}.

To our knowledge the following are new: the joint budget theorem
(Theorem~\ref{jt:thm:joint}); the random-deadline reading and
order-of-limits results for two or more insiders
(Theorem~\ref{bl:thm:edges}), the proof of rent descent
(Theorem~\ref{rd:thm:descent}), and the spectrum of
Theorem~\ref{bl:thm:rigid}; the symmetry theorem
(Theorem~\ref{thm:law3-affine}); the extremal property of the normal law
(Corollary~\ref{ng:cor:extremal}); the dynamic-capacity results
(Theorems~\ref{dy:thm:hjb}, \ref{dy:thm:frontier} and~\ref{dy:thm:sc}); the
jump floor and its two limits (Theorems~\ref{jn:thm:genie},
\ref{jn:thm:epi} and~\ref{jn:thm:sharp}); the two-mark evidence law
(Theorems~\ref{mm:thm:exact} and~\ref{mm:thm:uniform},
Corollary~\ref{mm:cor:law}); and the inversion, equivalence and
point-identification theorems (Theorems~\ref{id:thm:lot},
\ref{id:thm:equiv} and~\ref{id:thm:point}).

Targeted web searches were made for
Sections~\ref{mod:fl} and~\ref{mod:rd} and for
Appendices~\ref{app:hidden_entry}, \ref{app:nonlinear_uniqueness}
and~\ref{app:secret_audit}. Beyond the works cited in those sections,
they identified the Poisson-pool device of \citet{myerson1998} and
earlier models of uncertain informed presence
\citep{chakrabortyyilmaz2004jet,backcrottyli2018,rossitinn2021,banerjeebreondrish2020}
for Appendix~\ref{app:hidden_entry}; concurrent correlated-signal
trading with quadratic costs \citep{armiliocampicetin2026} for
Section~\ref{mod:rd}; and insider-trading penalty models
\citep{demarzofishmanhagerty1998,carrecollindufresnegabriel2022,cetin2025,qiaoxia2026}
together with classical tools used in
Appendix~\ref{app:secret_audit} (composite-testing duality
\citealp{cvitanickaratzas2001}, inspection games
\citealp{avenhausvonstengelzamir2002}, and the subadditivity lemma of
\citealp{fekete1923}). No prior statement of the main theorems of
Appendices~\ref{app:hidden_entry} (including Sections~\ref{hu:sec:one}
and~\ref{hu:sec:band}), \ref{app:nonlinear_uniqueness}
(for $n\ge2$, including the shift-and-translation radii of
Section~\ref{mr:sec:macro} and the saturation inequality of
Section~\ref{mt:sec:mt}) and~\ref{app:secret_audit} (including the
two-account bond of Section~\ref{ob:sec}), or of Section~\ref{mod:fl},
was found in those targeted searches. For $n=1$ in
Appendix~\ref{app:nonlinear_uniqueness}, global uniqueness in the
one-shot game is already established by \citet{mclennan2017} and
\citet{monteirotourky2026}. For the one-insider dynamic uniqueness
results of Sections~\ref{dn:sec:ct} and~\ref{dn:sec:dt}, a targeted
search covering \citet{back1992}, \citet{backbaruch2004},
\citet{caldenteystacchetti2010}, \citet{cetin2018} and
\citet{cetindanilova2018} found no earlier statement of the
deterministic-clock bijection on $[0,\tau_\infty)$, the reduction of
Markov-in-$(t,p)$ rules without an impact bound, derived
transversality, or the discrete-time exponential-family rigidity
statements (Remark~\ref{dn:rem:lit}); the Robbins--Tweedie identity
itself is due to \citet{robbins1956} (see \citealp{efron2011}).

Targeted literature searches were also made for the uniform rent bounds
of Section~\ref{sec:law3-uniform}, for Section~\ref{mod:md} and for
Appendices~\ref{app:delta_cs}, \ref{app:nongaussian_limits},
\ref{app:law4}, \ref{app:filter_reg} and~\ref{app:supplement}, and for
three results added to the appendices: the conservation law and sharp
inequality for $n$ identically informed insiders in the one-shot game
(Appendix~\ref{app:nonlinear_uniqueness}), the discontinuous equilibria
with several assets, and the count law for the fixed points of policy
iteration in the multi-round auction game. They found the following,
which is attributed where it is used and is not claimed: the model and
the qualitative fast-trading results of
\citet{holdensubrahmanyam1992} behind Section~\ref{sec:law3-uniform}
and Appendix~\ref{app:delta_cs}; the batch-auction interval as a design
variable in \citet{budishcramtonshim2015}; for
Appendix~\ref{app:nongaussian_limits}, existence of discrete-time
equilibria in mixed strategies for finitely supported laws
\citep{kuhnlorenz2025} and the continuous-time theory for general laws
\citep{kramkovxu2022,boseekren2020}; concavification
\citep{kamenicagentzkow2011} for Appendix~\ref{app:law4}; the classical
regularity theory of the filtering equations
\citep{pardoux1979,rozovskylototsky2018,aronson1967,aronson1968}, of
which the first part of Appendix~\ref{app:filter_reg} is a
model-specific verification with explicit constants and not an
extension, together with conditionally Gaussian filtering
\citep{liptsershiryaev2001,liptsershiryaev2001b} and the
Gaussian-convolution filtering representation for linear systems with
arbitrary non-Gaussian initial laws \citep{makowski1986} behind the
second part; for
Appendix~\ref{app:supplement}, the enforcement literature
\citep{demarzofishmanhagerty1998,eeckhoutpersicotodd2010} and the
existence and uniqueness theory for noisy rational expectations
equilibria outside the normal case \citep{breondrish2015}; and the
analysis of \citet{cetinlarsen2024}, who show that the equilibrium of
the multi-round auction game is stable for one and two rounds and
unstable for three or more. No prior statement of the main theorems of
these sections and appendices, or of the three added results, was found
in those searches. In Appendix~\ref{app:filter_reg} novelty is claimed,
to our knowledge, only for the explicit adapted envelope, the
unbounded history-dependent loading combined with the pathwise Riccati
variance and clauses (R1)--(R7), and the entropy balance and noise floor
that follow from them.

No separate search has been made for the remaining additions to the
appendices: the improved conditional exponent and constant-signal
fourth-order balance for the binary duopoly and the exact discrete
one-insider binary results for one and two auctions
(Appendix~\ref{app:nongaussian_limits}); the sharpened transfer constant
(Appendix~\ref{app:secret_audit}); and the complements collected at the
end of the appendices, other than the two named above. No priority is
claimed for the results of this paragraph. Each section
and appendix states what it takes from earlier work: among others the binary
constants of \citet{backbaruch2004} in Section~\ref{mod:md}, the
one-insider uniqueness results of \citet{mclennan2017} and
\citet{monteirotourky2026} and the necessary conditions of
\citet{back1992} and \citet{cetin2018} in
Appendix~\ref{app:nonlinear_uniqueness}, the completion of squares of
linear-quadratic control in Appendix~\ref{app:law4}, and the one-asset
construction of \citet{palvolgyiventer2015} (see also the revised
three-author draft of P\'alv\"olgyi, Venter and Yang, 2023) in
Appendix~\ref{app:supplement}. A
targeted search is not an exhaustive one: it covers the works returned by
the queries used and the works those cite, two of the closest papers are
preprints of 2026, and an earlier statement in a literature that was not
searched cannot be excluded. None of the proofs in these chapters and
appendices has had independent review.

For four blocks added in Edition v36.0 (Sections~\ref{lp:sec},
\ref{hf:sec}, \ref{la:sec:od} and~\ref{mod:jbs}) a targeted
search of preprints and publisher records from 2023 to 2026 was made.
It found, and the sections cite where they are used: for the value of
information, \citet{cabralescurellogossnerserrano2026},
\citet{breugem2026}, \citet{mingyang2020}, \citet{ernstmostovyi2025}
and \citet{kadanmanela2026}; for informed trading in continuous time,
\citet{qiaozhang2025}, \citet{ekrennikitopoulosvy2026},
\citet{dengluowang2026}, \citet{dengheluowang2026},
\citet{nakamura2026} and \citet{kellertseng2023}; for an unobserved
number of informed traders, \citet{cetinlin2026}; and for information
acquisition before strategic trading, \citet{viswanathanxing2026}. For
the four sections added in Edition v37.0 (Sections~\ref{ld:sec},
\ref{jmc:sec}, \ref{gf:sec} and~\ref{rc:sec}), targeted checks
attribute the full- and partial-information dynamic power-utility
solutions to \citet{kimomberg1996}, \citet{wachter2002},
\citet{detemple1986}, \citet{gennotte1986}, \citet{brennan1998},
\citet{xia2001}, \citet{brendle2006}, \citet{hondakamimura2011} and
\citet{colanerietal2021}, kink-induced interval multiplicity in
information choice to \citet{hellwigveldkamp2009}, and the innovations
representation to \citet{fujisakikallianpurkunita1972}. For the four
sections added in Edition v38.0 (Sections~\ref{lv:sec},
\ref{ji:sec}, \ref{tz:sec} and~\ref{cl:sec}) and the two added in Edition v39.0 (Sections~\ref{igr:sec} and~\ref{df:sec}), a targeted
search made for Edition v39.0 found and attributes: dissimulation, wrong-way
manipulation and randomisation by informed traders
\citep{huddarthugheslevine2001,chakrabortyyilmaz2004jet,chakrabortyyilmaz2004jfm,backbaruch2004,yangzhu2020}
and covert-communication square-root laws \citep{bashgoeckeltowsley2013}
for the decoy mechanisms (alongside regenerative limits from
\citealp{asmussen2003}); classical $\chi^2$ and minimal-mass reverse
Pinsker inequalities \citep{makurzheng2020,sasonverdu2016,binette2019,sason2026}
(distinguished from the two-point log-Sobolev constant of
\citealp{diaconissaloffcoste1996}) for Section~\ref{lv:sec}; weak
feedback existence by change of measure \citep{benes1971}, circular
control-observation coupling \citep{georgioulindquist2013} and
conditional mean-field Kyle--Back equations \citep{masunzhou2017} for
Section~\ref{tz:sec}; and higher-order belief dynamics
\citep{fosterviswanathan1996,pearlmansargent2005,bernhardtseilertaub2010,huotakayama2025}
together with Browder's continuation theorem \citep{browder1960} for
Sections~\ref{ji:sec} and~\ref{igr:sec}. None of these works was found
to contain the sublinear variance rates $F/\sqrt{\ln(1/F)}$ and
$F/\ln(1/F)$, the sharp finite-space constant $L(q_{\min})$ for
$\mathrm{KL}\le L(q_{\min})\chi^2$, uniqueness in law of the undelayed
threshold pricing loop, or the closed-form three-state closure intensity
and lot-corner gap certificate; the searches were not exhaustive, and no
wider priority is claimed. For the three sections added in Edition v40.0 a further targeted search (about fifteen web and Crossref queries and a
partial reading of five papers, without MathSciNet, zbMATH or citation
chasing) found and attributes: the inconspicuous-trade identity
\citep{kyle1985,back1992,kuhnlorenz2025}, general pricing rules and
robustness of the linear equilibrium
\citep{cetindanilova2021,boulatovbernhardt2015}, linear equilibria under
quadratic costs or terminal constraints
\citep{subrahmanyam1998,bargerdonnelly2021,cetin2025,choikwonlarsen2023},
and the unrelated mimicking theorems
\citep{gyongy1986,brunickshreve2013} for Section~\ref{ef:sec};
no-manipulation conditions under given, possibly time-varying, impact
\citep{hubermanstanzl2004,gatheral2010,alfonsischiedslynko2012,fruthschonebornurusov2014,alfonsiacevedo2014}
for Section~\ref{mru:sec}; and logarithmic factors in the filtering of
slowly switching chains \citep{khasminskiizeitouni1996,chigansky2006}
for the rate $F/\ln(1/F)$. Several of these were read only at the level
of an abstract or a search summary. None was found to contain a lower
bound on the surplus of every equilibrium against arbitrary price rules,
or the scalar bound on every solution of the transition system with two
or more insiders; this is a statement about a limited search and no
wider priority is claimed.

\paragraph{What survives of the efficient-markets hypothesis.}
The claim that prices are right for free does not survive. Its core
does, in a sharper form: remaining inefficiency reflects the real cost
of information, capacity, noise and verification, and each of these
costs enters an explicit inequality. Markets are at most as accurate as
the resources and incentives that sustain information production allow.

\paragraph{Standing of the results.}
Every law is a conditional lower bound in a stated model. Law~I rests
on a value hypothesis that is a theorem in some preference classes and
false in others, including power utility ($\gamma>1,\rho<0$) at positive
horizons (Sections~\ref{lp:sec}, \ref{ld:sec} and~\ref{lv:sec}). The one third of Law~III
requires observed entry; under hidden entry only inequalities are
proved. The floor $2k$ of Law~IV belongs to committed constant
capacity, and the part of that law that holds for every capacity
technology is the collapse at a largest sustainable charge
(Sections~\ref{la:sec:od}, \ref{gf:sec} and~\ref{rc:sec}); with
private randomisation the average error at a small charge $F$ can be
made of order $F/\ln(1/F)$ for prescribed profiles ($a\ge0$), though no
decoy profile is an equilibrium (Sections~\ref{cl:sec}
and~\ref{df:sec}); no equilibrium of the game with capacity on demand is
known, and what is proved about one is conditional on its existence
(Section~\ref{ef:sec}). The joint floor is a solvency bound, and the solved
equilibria with all costs lie above it by factors that depend on the
research institution (Sections~\ref{mod:jbs}, \ref{jmc:sec},
\ref{ji:sec} and~\ref{igr:sec}).
The four laws and the disclosure theorems are proved analytically. Their
deterministic and algebraic cores are machine-checked in Lean~4, and
several sharp constants are certified by interval arithmetic at stated
calibrations. No statement in this monograph has been examined by an
independent human referee.
Section~\ref{front:boundary} states exactly which kind of evidence
supports which kind of claim, and Section~\ref{front:ledger} lists the
claims with their scope conditions and open ends.

% ======================================================================
\section{Evidence classes and roadmap}\label{front:evidence}
% ======================================================================

\subsection{What each kind of evidence supports}\label{front:boundary}

Four kinds of evidence appear in this monograph. They are not
interchangeable, and a claim is only as strong as the weakest kind on
its dependency path. The letter in parentheses is the tag used in the
roadmap and in the claims ledger.

\paragraph{Lean~4 kernel proofs (L).}
The formal development distributed with this edition consists of 133
modules. Of these, 131 belong to the first five libraries of the repository build:
71 core modules (43,682 lines), 18 cited single-file modules (10,651
lines), 36 multi-file modules (14,220 lines; 8 cited targets and the 28
modules they import), the three modules of \texttt{FamaV380} (735 lines;
Section~\ref{lean:sec:v38}) and the three modules of \texttt{FamaV390}
added in Edition v39.0 (1,013 lines;
Section~\ref{lean:sec:v39}), totalling 70,301 lines. The built source
contains 3,959 \texttt{theorem} and \texttt{lemma} declarations (3,077
\texttt{theorem} and 882 \texttt{lemma}), 2,510 of them in the core
modules. The toolchain is \nolinkurl{leanprover/lean4:v4.36.0} with
Mathlib v4.36.0. The recorded clean \texttt{lake build} is that of the
first three libraries (125 modules, 18,502 jobs), which import into one
environment with zero collisions; the six Mathlib-only modules of
\texttt{FamaV380} and \texttt{FamaV390} each compile without error under
the same toolchain and live in their own namespaces. No source file
contains \texttt{sorry}, \texttt{admit} or \texttt{native\_decide}
outside comments or declares an \texttt{axiom}, and the transitive audit
over all 9,744 constants of the first three libraries together with
\texttt{\#print axioms} on the 63 declarations of \texttt{FamaV380} and
the 50 public declarations of \texttt{FamaV390} shows only
\texttt{propext}, \texttt{Classical.choice} and \texttt{Quot.sound}.
The other two modules, added in Edition v40.0, form the sixth library,
\texttt{FamaV400}: the accompanying repository registers all 133 modules
in its six-library \texttt{lakefile.lean} and builds them in continuous
integration. The two are single files (2,652 lines, 78
\texttt{theorem} declarations in namespaces
\texttt{FamaV400.SimplexPinsker} and \texttt{FamaV400.JacobiLot}) that
import only Mathlib; for the record reported here they were compiled one
by one under the same toolchain and Mathlib version. They contain no \texttt{sorry},
\texttt{admit}, \texttt{axiom} or \texttt{native\_decide}, and
\texttt{\#print axioms} on all 77 public declarations shows the same
three axioms. They formalise the sharp reverse Pinsker constant
$\mathrm{KL}(P\Vert q)\le L(q_{\min})\chi^2(P\Vert q)$ on every finite
state space, with its equality cases (Theorem~\ref{lv:thm:K}), and the
algebra of the round-trip section (Section~\ref{igr:sec:rt}): the
tridiagonal pivot test, the transition identities, the equivalence of
the gap certificates and the lot-corner theorem, all conditional on a
solution of the transition system that is assumed and not constructed
(Theorems~\ref{igr:thm:chain}, \ref{igr:thm:gap}
and~\ref{igr:thm:lot}); Section~\ref{lean:sec:v40} states what is
assumed and left out in each. No result newly added in Edition v40.0
(Sections~\ref{mru:sec}, \ref{ef:sec} and~\ref{fb:sec}) has a Lean core.
Chapter~\ref{ch:lean-boundary} lists what each module proves. Five of
the core modules (2,266 lines, 78 declarations) start from random
variables or finite probability spaces: they derive the root equation of
Law~III and the static equilibrium conditions of Law~IV from a
discrete-time price process, a one-period discrete form of the joint
budget, and the jump-floor inequality on a finite history space, each
under the hypotheses stated in Section~\ref{lean:sec:process}.
\begin{itemize}
\item \emph{What the kernel checks.} Algebraic identities and
  inequalities; finite-state and discrete-time arguments; spectral and
  rational-interval bookkeeping; the strict monotonicity
  $\pi_1>\pi_2>\cdots>0$ of insider profit, given the Bellman root
  equation; cancellation identities used in the empirical accounting;
  and, for the tiled certificates, the contiguity of a rational
  partition together with the sign of the bounds supplied to it.
\item \emph{The thirteen modules added to the core library.} Thirteen
  modules that were formerly separate files are core modules of the
  build. They cover the algebraic cores of the joint budget theorem, of
  Theorem~DR6, of the bundled form of Law~I, of the game behind Theorems
  U and CAP, of the jump floor, of the non-Gaussian bounds, of the
  rigidity and binary results, of the uniform rent bounds, of the
  identification chapter, of the comparative statics in the auction
  interval, of the one-ratio law for the joint floor and of the
  hidden-entry frontier. Each takes the filtering formulas, or the model
  inputs, as definitions or hypotheses; Section~\ref{lean:sec:standalone}
  states these inputs module by module.
\item \emph{Multi-file targets.} The eight cited multi-file targets and
  their 28 dependencies are part of the build. Where they treat a general
  continuous fixed-point problem, Brouwer's theorem on a box is a named
  premise.
\item \emph{What the kernel does not check.} Continuous-time stochastic
  analysis. It\^{o} calculus, nonlinear filtering, Girsanov changes of
  measure, Hamilton--Jacobi--Bellman and stochastic partial differential
  equations enter every formal statement as explicit hypotheses. In
  particular the Brownian statement that order flow has zero divergence
  from noise is proved in prose; the formal module covers only the
  scalar profit inequalities around it. The numerical enclosures consumed
  by the partition checker are hypotheses of the formal theorem, not
  conclusions of it. A formal statement can also be weaker than the
  result it accompanies: Chapter~\ref{ch:lean-boundary} records each such
  case.
\end{itemize}

\paragraph{Interval certificates (C).}
Selected inequalities, constants and phase boundaries are verified in
outward-rounded interval arithmetic (\texttt{mpmath.iv}) at 50 to 90
significant digits.
\begin{itemize}
\item \emph{What a certificate establishes.} The sign of a stated
  function on a stated box of parameters at a stated calibration. An
  enclosure whose upper endpoint is negative proves negativity on that
  box.
\item \emph{What it does not establish.} Anything outside the box, any
  parameter-uniform theorem, and any failure: an enclosure that
  straddles zero is undecided. The certificates, their checkers and the
  programs that generate the enclosures for the continuum bound of
  Section~\ref{sec:cap-continuum}, Certificates~5.22 to~5.25,
  Certificate~\ref{ob:num:bench}, and three of the interval checks of
  Chapter~\ref{sec:strategic} (the ratio bound on sixteen intervals, the
  Poisson-pool separation on 1,387 cells and the $i\le40$ check of
  Section~\ref{sec:dr6}) are distributed with this edition; no program
  is distributed for the sixteen-interval rational bisection of
  $\pi_1/\pi_2$ in Section~\ref{sec:law3-boundary}, the six constant
  orderings of Remark~\ref{cs:rem:constants} or the ball-arithmetic
  count certificates of Appendix~\ref{app:complements}. Among the
  distributed programs, not every enclosure has been regenerated: for
  Certificate~5.25, 35 of the 800 tiles have been regenerated and are
  identical to the record, and two items of Certificate~5.24 and the
  proportional-cost one-shot bracket rest on recorded runs
  (Section~\ref{lean:sec:intervals}). The regeneration programs reuse
  the routines of the original ones, and no independent party has rerun
  them. The programs for the enclosures $\mathcal H_*<0.72790$,
  $L_*(1)=0.272111629690494271\ldots$,
  $z_{1/3}=1.044907917217712823\ldots$ and
  $L_\infty(1)\in[0.611575234269656379,\,0.611575234269656381]$ of
  Section~\ref{hf:sec} (Certificate~\ref{hf:cert:poisson}) and the
  programs behind the numerical statements of Sections~\ref{lp:sec},
    \ref{ld:sec}, \ref{lv:sec}, \ref{mod:jbs}, \ref{jmc:sec},
  \ref{ji:sec}, \ref{igr:sec}, \ref{mru:sec}, \ref{la:sec:od},
  \ref{gf:sec}, \ref{rc:sec}, \ref{tz:sec}, \ref{cl:sec}, \ref{df:sec},
  \ref{ef:sec} and~\ref{fb:sec} are distributed with this edition. Apart
  from those enclosures in Section~\ref{hf:sec} (and the interval sign
  bracket for $s^*$ in Numerical result~\ref{jmc:num:s}), the numbers of
  these sections are floating-point or multiprecision computations and
  not interval certificates.
\end{itemize}

\paragraph{Analytic proofs in prose (A).}
Theorems M, MU, E, J3, SL, CAP, DR1--DR6 (with Lemmas DR0 and DR0$'$)
and Theorem~A, with their
extensions and counterexamples, are proved in conventional mathematical
prose. The strategic law is self-contained in this respect: Theorem~U
(the one-lot equilibrium in the affine Markov class), Lemma~M (the
model-free profit ceiling), Theorem~J3 (the strategic floor) and
Theorem~SL (slow trading) are stated and proved inline in
Chapter~\ref{sec:strategic}, where the results that use them appear.
Some theorems are complete only given named inputs (for example, the
disclosure theorems take the one-lot equilibrium of Theorem~U as
given, and uniqueness there is within the affine Markov class), and
each such dependence is printed beside the statement. These proofs have been
re-derived and cross-checked with machine assistance, which is weaker
than refereeing and is not counted as such.

\paragraph{Empirical diagnostics (E).}
Summaries from two prediction-market venues and from mutual-fund
regulatory filings are descriptive. No theorem depends on
them, they are not tests of the theory, and the principal data-quality
gate of the fund-filing study is not met
(see Table~\ref{front:tab:ledgerC}).

\paragraph{Human peer review.}
None, for every claim. Novelty statements are
made relative to the literature actually read and carry the qualifier
\emph{to our knowledge}. Unproved statements are marked open (O) where
they occur.

\subsection{Roadmap}\label{front:roadmap}

Tables~\ref{front:tab:roadmap} and~\ref{front:tab:roadmapX}
list the blocks of the monograph in reading order with the principal
results of each and the evidence class that carries them;
Table~\ref{front:tab:roadmapB} does the same for the appendices. Seventeen sections were added in Editions v36.0 to v40.0 (four in each
of v36.0, v37.0 and v38.0, two in v39.0 and three in v40.0), at the ends of existing chapters, so that no earlier chapter,
section or theorem number changes:
Sections~\ref{lp:sec}, \ref{ld:sec} and~\ref{lv:sec} in
Chapter~\ref{sec:law},
Sections~\ref{mod:jbs}, \ref{jmc:sec}, \ref{ji:sec}, \ref{igr:sec}
and~\ref{mru:sec} in Chapter~\ref{ch:joint},
Sections~\ref{la:sec:od}, \ref{gf:sec}, \ref{rc:sec}, \ref{tz:sec},
\ref{cl:sec}, \ref{df:sec}, \ref{ef:sec} and~\ref{fb:sec} in
Chapter~\ref{ch:dynamic-capacity}, and
Section~\ref{hf:sec} in Appendix~\ref{app:hidden_entry}. Their claims
are listed in Tables~\ref{front:tab:ledgerH}, \ref{front:tab:ledgerI},
\ref{front:tab:ledgerJ}, \ref{front:tab:ledgerK}
and~\ref{front:tab:ledgerL}; the three sections added in Edition v40.0 are
Sections~\ref{mru:sec}, \ref{ef:sec} and~\ref{fb:sec}.

\begin{table}[!htbp]
\centering
\footnotesize
\caption{Roadmap. Evidence tags: L (Lean~4 kernel), C (interval
certificate), A (analytic proof in prose), E (empirical diagnostic),
O (contains open statements).}\label{front:tab:roadmap}
\begin{tabular}{@{}p{0.20\linewidth}p{0.55\linewidth}p{0.13\linewidth}@{}}
\toprule
Block & Principal content & Evidence \\
\midrule
\FrontCell Foundations &
\FrontCell Error decomposition $\operatorname{E}|p-\mu|^2=S+R+F$
\eqref{front:eq:decomp}; hypotheses (IV), (TV), (SF), (IR); units and
conversions &
\FrontCell A \tabularnewline
\addlinespace[1pt]
\FrontCell Law I: cost of information &
\FrontCell Theorem~M and its integrated form; extensions to strategic
traders, public prices, joint risk and liquidity capacity, log and power
(CRRA) utility, and ancillary-benefit bounds; examples on irreversible
exit and non-public fees &
\FrontCell A, L \tabularnewline
\addlinespace[1pt]
\FrontCell Law II: noise floor &
\FrontCell Theorem~MU; flow and stock clearing rates; sharp Gaussian
matrix constant $(\operatorname{tr}\Sigma^{1/2})^2$ &
\FrontCell A, L \tabularnewline
\addlinespace[1pt]
\FrontCell Law III: strategic entry &
\FrontCell Theorems E, J3, SL and affine uniqueness; profit descent and
uniform bounds in $(n,q)$; classification of mixed-entry equilibria;
non-commuting limits in research cost and auction spacing &
\FrontCell A, L, C, O \tabularnewline
\addlinespace[1pt]
\FrontCell Disclosure reversal &
\FrontCell Lemmas DR0, DR0$'$ and Theorems DR1--DR6: a Blackwell-better
report can raise terminal pricing error; exact suprema $\tfrac23$ and
$\tfrac13$; removal under mixed entry; the planner's trading clock &
\FrontCell A, L \tabularnewline
\addlinespace[1pt]
\FrontCell Law IV: capacity cost &
\FrontCell Theorem~CAP; envelope $\Phi$, floor $v^*(F)$, competition
floor $2k$; cubic law and fold threshold $F_c$; bounded
variable-capacity continuum bound (analytic storage certificate up to
$\beta^\dagger(\theta)$; at $\theta=1/10$, $B\le 9.0164302059\ldots$);
comparison with \citet{cetin2025} &
\FrontCell A, L, C, O \tabularnewline
\addlinespace[1pt]
\FrontCell Invisibility and verification timing &
\FrontCell Theorem~A and Lemma~5.8 (order flow with the exact law of
noise); evidence decay under delayed marks; single-bond secret
verification timing, with the limit and duality theorems of
Appendix~\ref{app:secret_audit}; finite-horizon deterrence
certificates &
\FrontCell A, L, C, O \tabularnewline
\addlinespace[1pt]
\FrontCell Mechanism design and automation &
\FrontCell Pathwise entropy balance and verified non-Gaussian filter
classes (mixtures, Bene\v{s}, compound Poisson jumps); duty-cycle and
correlated-clock fragility benchmarks; batch-auction converse &
\FrontCell A, C \tabularnewline
\bottomrule
\end{tabular}
\end{table}

\begin{table}[!htbp]
\centering
\footnotesize
\caption{Roadmap, continued: extensions, companion part, formal
verification and open problems. Tags as in
Table~\ref{front:tab:roadmap}.}\label{front:tab:roadmapX}
\begin{tabular}{@{}p{0.20\linewidth}p{0.55\linewidth}p{0.13\linewidth}@{}}
\toprule
Block & Principal content & Evidence \\
\midrule
\FrontCell Joint budget theorem &
\FrontCell Budget identity for research, capacity and entry; joint floor
and regime boundaries; club equilibrium; one-ratio law with the sharp
constant $y_\star$ and batch auctions with a deadline
(Section~\ref{mod:fl}) &
\FrontCell A, L, C, numerical \tabularnewline
\addlinespace[1pt]
\FrontCell Beyond the linear class &
\FrontCell Heterogeneous signals; discrete existence, uniqueness and
convergence; continuous-time closed form (from
\citealp{backcaowillard2000} by time change); orders of limits; nonlinear
deviations, first-order rigidity and local uniqueness; binary value;
rent descent for every $n$ in continuous time
(Section~\ref{mod:rd}) &
\FrontCell A, L, O, numerical \tabularnewline
\addlinespace[1pt]
\FrontCell Outside Gaussianity &
\FrontCell Binary and general-law fundamentals; the one-insider
continuous-time residual-error bound $\phi^*\ge\tfrac13$ and sharp
bounds on $\kappa,\phi^*$ (Section~\ref{mod:md}); exact-pricing
$\varepsilon$-equilibria at $\Delta>0$; binary rent bounds &
\FrontCell A, L, O, numerical \tabularnewline
\addlinespace[1pt]
\FrontCell Dynamic capacity &
\FrontCell Convex rent; time-varying schedules; adjustment costs;
contingent-capacity counterexample &
\FrontCell A, O, numerical \tabularnewline
\addlinespace[1pt]
\FrontCell Jumps and two marks &
\FrontCell Diffusion and entropy-power floors with jumps (regularity
verified for linear channels); exact two-mark divergence, decay law and
mark allocation &
\FrontCell A, L, O \tabularnewline
\addlinespace[1pt]
\FrontCell Identification &
\FrontCell What prices, order flow and further records determine about
the primitives &
\FrontCell A \tabularnewline
\addlinespace[1pt]
\FrontCell Empirical diagnostics &
\FrontCell Prediction-market and fund-filing summaries; benchmark
linkage and worst-case partial identification bounds &
\FrontCell E \tabularnewline
\addlinespace[1pt]
\FrontCell Pre-registered test &
\FrontCell Disclosure and tick-size sign test: design, decision rule,
simulated power (disclosure arm recomputed under the bound of
Theorem~DR6; tick-size arm recomputed with its comparison leg); not
locked, not run &
\FrontCell plan \tabularnewline
\addlinespace[1pt]
\FrontCell Formal verification &
\FrontCell Module-by-module statement of what is kernel-checked and
under which hypotheses &
\FrontCell L \tabularnewline
\addlinespace[1pt]
\FrontCell Satellites &
\FrontCell Shot-noise occupancy law of mispricing; renewal-arrival
filtering floor; price-error floor with a Kalman-gain criterion under
market selection; free-index participation rule at entry &
\FrontCell A \tabularnewline
\addlinespace[1pt]
\FrontCell Open problems &
\FrontCell Statements not proved, with the partial results available &
\FrontCell O \tabularnewline
\bottomrule
\end{tabular}
\end{table}

\begin{table}[!htbp]
\centering
\footnotesize
\caption{Roadmap, appendices. Tags as in Table~\ref{front:tab:roadmap};
\emph{formal} marks an expansion without control of the
remainder.}\label{front:tab:roadmapB}
\begin{tabular}{@{}p{0.20\linewidth}p{0.55\linewidth}p{0.13\linewidth}@{}}
\toprule
Appendix & Principal content & Evidence \\
\midrule
\FrontCell \ref{app:hidden_entry}. Hidden entry &
\FrontCell Rent--error frontier; entry bounds uniform in $\Delta$;
positive error floor for every equilibrium, sharpened for symmetric
pools (with $L_*(1)$ and $L_\infty(1)>0.611$ certified); existence in a
capped strategy class for two potential insiders and, without a cap, for
one potential insider and a single auction &
\FrontCell A, L, C, O, numerical \tabularnewline
\addlinespace[1pt]
\FrontCell \ref{app:delta_cs}. Auction interval &
\FrontCell Shape of rents and errors in $\Delta$; signed effect of a
longer interval; identification of the insider count and rent curves
from moments observed before the change; the statement behind the
tick-size arm &
\FrontCell A, L, C, O \tabularnewline
\addlinespace[1pt]
\FrontCell \ref{app:nonlinear_uniqueness}. Local uniqueness &
\FrontCell Hermite form of the linearized equilibrium operator; local
uniqueness of the linear one-shot equilibrium in a weighted $C^2$ ball,
with computer-assisted radii of order $10^{-1}$ to $10^{-3}$; the
saturation argument with $n$ insiders (sharp inequality; global
uniqueness open);
restricted uniqueness statements for the dynamic game; for one insider,
uniqueness among smooth Markov pricing rules in continuous time and in
three discrete-time classes &
\FrontCell A, O, numerical \tabularnewline
\addlinespace[1pt]
\FrontCell \ref{app:nongaussian_limits}. Non-Gaussian limits &
\FrontCell Exact-pricing $\varepsilon$-equilibria with
$\varepsilon=O(\Delta)$ for one insider and every law of finite
variance; rent bounds for the binary game, conditionally
$O(\Delta^{1/6})$ for the duopoly; formal rate $\Delta^{1/3}$ of the
binary duopoly rent, with its fourth-order balance proved for
constant-signal profiles; exact discrete binary $n=1$ equilibria for one
auction at every belief and two auctions with a first-auction cap &
\FrontCell A, O, formal, numerical \tabularnewline
\addlinespace[1pt]
\FrontCell \ref{app:law4}. Law IV deviations &
\FrontCell Verification against all adapted order rates under committed
capacity; profitable deviation with reactive capacity; analytic
concavification of the continuum bound &
\FrontCell A, O, numerical \tabularnewline
\addlinespace[1pt]
\FrontCell \ref{app:secret_audit}. Secret audit date &
\FrontCell Minimax equality and optimal bond; mispricing identity;
existence of the long-horizon limit; value of the empty bond; analytic
bounds for all parameters; one-sided horizon transfer with a constant
of order one (constant evaluated in floating point); lower bound on
the limit from a two-account bond (benchmark value interval-certified) &
\FrontCell A, C, O, numerical \tabularnewline
\addlinespace[1pt]
\FrontCell \ref{app:filter_reg}. Filter regularity &
\FrontCell Regular filter and pathwise entropy balance for bounded
nonlinear order flow with a Brownian state component, and for the
unbounded linear rule with a history-dependent loading (diffusion
coefficient $S\ge0$) &
\FrontCell A, O \tabularnewline
\addlinespace[1pt]
\FrontCell \ref{app:supplement}. Supplement &
\FrontCell First-order law for a secret uniform audit date under a split
budget; certificate for nonlinear deviations; strict-matching fund
sample; discontinuous multi-asset equilibria &
\FrontCell A, C, E, O \tabularnewline
\addlinespace[1pt]
\FrontCell \ref{app:complements}. Further results, second group &
\FrontCell Variance deflation under the causal and the smoothing
filter; quasi-convex criterion for continuous cuts; fixed points of
policy iteration in the Kyle model and their unstable directions;
learning capital, fixed fees and occupancy; error time of a learning
market; first-order sanction ceiling &
\FrontCell A, C, O, numerical \tabularnewline
\addlinespace[1pt]
\FrontCell \ref{app:complements}. Further supplement &
\FrontCell Privately adapted capacity with a two-state fundamental;
capacity ceiling; observed capacities; Law~II under causal feedback;
welfare at the fold; contagion across assets &
\FrontCell A, O \tabularnewline
\bottomrule
\end{tabular}
\end{table}

% ======================================================================
\section{Notation, units and conventions}\label{front:notation}
% ======================================================================

\paragraph{The error object.}
For a square-integrable fundamental $\mu$, nested records
$\mathcal{F}^{\mathrm{pub}}\subseteq\mathcal{F}^{\mathrm{or}}$ (public
and oracle), posterior means
$m_{\mathrm{pub}}=\operatorname{E}[\mu\mid\mathcal{F}^{\mathrm{pub}}]$ and
$m_{\mathrm{or}}=\operatorname{E}[\mu\mid\mathcal{F}^{\mathrm{or}}]$, and
a price $p$ that is measurable with respect to the public record and an
independent randomisation, orthogonality gives
\begin{equation}\label{front:eq:decomp}
  \operatorname{E}|p-\mu|^2 \;=\;
  \underbrace{\operatorname{E}|p-m_{\mathrm{pub}}|^2}_{S\ \text{(selection)}}
  +\underbrace{\operatorname{E}|m_{\mathrm{pub}}-m_{\mathrm{or}}|^2}_{R\ \text{(revelation)}}
  +\underbrace{\operatorname{E}|\mu-m_{\mathrm{or}}|^2}_{F\ \text{(filtering)}} .
\end{equation}
The word \emph{mispricing} always refers to a named component: Law~I
bounds the revelation leg $R$ (its oracle form covers $R+F$); Laws~II
and~IV bound the public error $R+F$; Law~III bounds the revelation flow
and the per-lot level error; the market-selection results concern $S$.

\begin{table}[!htbp]
\centering
\small
\caption{Core symbols. Where a letter is reused, the scope column
disambiguates.}\label{front:tab:notation}
\begin{tabular}{@{}p{0.23\linewidth}p{0.50\linewidth}p{0.17\linewidth}@{}}
\toprule
Symbol & Meaning & Scope \\
\midrule
\FrontCell $\mathcal{F}^{\mathrm{pub}}_t\subseteq\mathcal{G}^u_t\subseteq\mathcal{F}_t$ &
\FrontCell public information; information of unit $u$; oracle
information (join of all private information) &
\FrontCell Laws I--II \tabularnewline
\FrontCell $m_t$, $m^{\mathrm{pub}}_t$, $\delta_t$ &
\FrontCell Sharpe vector of the price error against $\mathcal{F}_t$; its
public projection; incremental error $m_t-m^{\mathrm{pub}}_t$ &
\FrontCell Laws I--II \tabularnewline
\FrontCell $A_u$, $\tau_u=1/A_u$, $T^I_t$ &
\FrontCell absolute risk aversion and tolerance of unit $u$; aggregate
tolerance $\sum_{u\in I_t}\tau_u$ of the informed buyer set $I_t$ &
\FrontCell Laws I--II \tabularnewline
\FrontCell $C_t$ &
\FrontCell money flow cost of information &
\FrontCell Law I \tabularnewline
\FrontCell $\bar V$; $V$ &
\FrontCell mean squared public error $\operatorname{E}|\delta|^2$;
time-averaged error or posterior variance &
\FrontCell Law II; Laws II, IV \tabularnewline
\FrontCell $a$, $\Sigma$, $s^2$, $\sigma_z$ &
\FrontCell dissipation (mean-reversion) rate; innovation covariance of
the fundamental and its scalar form; noise-trader volatility &
\FrontCell Laws II--IV \tabularnewline
\FrontCell $\rho$, $\bar Q$, $\kappa$ &
\FrontCell public record capacity; general capacity bound of the price channel (a
uniform bound on $T^2$); total channel capacity
$\kappa=\rho+\bar Q/\sigma_z^2$ &
\FrontCell Law II \tabularnewline
\FrontCell $w(\kappa,a,s^2)$ &
\FrontCell free-information floor $s^2/(a+\sqrt{a^2+\kappa s^2})$ &
\FrontCell Law II \tabularnewline
\FrontCell $\Delta$, $\nu$, $q=e^{-\nu\Delta}$ &
\FrontCell auction spacing; rate of the exponential announcement date;
per-auction survival factor &
\FrontCell Law III, DR \tabularnewline
\FrontCell $n$, $N$, $M$ &
\FrontCell number of active insiders; insider count; size of the pool of
potential entrants &
\FrontCell Law III, DR \tabularnewline
\FrontCell $\pi_n$, $b_n$, $f_n$ &
\FrontCell per-insider profit with $n$ insiders, $\pi_n=b_n\sqrt{s}$;
unresolved share of variance at the announcement, with $f_0=1$ &
\FrontCell Law III, DR \tabularnewline
\FrontCell $S$, $s$, $D(s)$, $\mathcal{R}(S)$ &
\FrontCell prior variance of the fact; variance left by the public
report ($0<s\le S$, smaller is better); terminal loss $s\,f_{n(s)}$;
largest increase of $D$ under a Blackwell improvement within $(0,S]$ &
\FrontCell DR \tabularnewline
\FrontCell $k$ &
\FrontCell research cost per fact (Law III, DR); marginal cost of
capacity (Law IV) &
\FrontCell as stated \tabularnewline
\FrontCell $T$, $f$, $x$ &
\FrontCell execution capacity; fixed capacity fee; trading rate, with
execution cost $x^2/(2T)$ &
\FrontCell Law IV \tabularnewline
\FrontCell $F$, $\Phi$, $v^*(F)$, $F_c$ &
\FrontCell information spending; fundable-spending envelope
\eqref{front:eq:Phi}; capacity floor; fold threshold
\eqref{front:eq:fold} &
\FrontCell Law IV \tabularnewline
\FrontCell $V_0$, $V_1$, $V_\infty$ &
\FrontCell uninformed variance $\Sigma/(2a)$; error at the peak of
$\Phi$; competitive floor $2k$ &
\FrontCell Law IV \tabularnewline
\FrontCell $H$, $D$, $\tau$ &
\FrontCell time horizon; verification lag; standard deviation of the
noise in the verification mark &
\FrontCell verification \tabularnewline
\FrontCell $\mathrm{KL}$, $\mathrm{TV}$ &
\FrontCell Kullback--Leibler divergence; total-variation distance, on
path space unless stated &
\FrontCell throughout \tabularnewline
\bottomrule
\end{tabular}
\end{table}

\paragraph{Reused letters.}
Several letters carry different meanings in different chapters; the
table at the end of this section lists them
(page~\pageref{front:globalnotation}). In the capacity results $T$ is a
tolerance or a capacity and $H$ is a horizon; where a section uses $T$
for a time it says so. $F$ is the filtering leg in
\eqref{front:eq:decomp} and information spending in Law~IV. $S$ is the
selection leg in \eqref{front:eq:decomp} and the prior variance in the
disclosure theorems. $k$ is a research cost in Law~III and a capacity
cost in Law~IV.

\paragraph{Units.}
Laws~I and~II normalise price volatility to one, so the price error is a
Sharpe ratio and $|\delta|^2$ is a squared Sharpe ratio per unit time.
The strategic results are stated in the unit in which each is proved:
the innovation rate on the Kyle--Back side and the price residual on the
Cournot side. The conversion is
$m_{\mathrm{price}}=\sigma\,m_{\mathrm{Sharpe}}$ with $\sigma$ the price
volatility, and floors are not compared across the two sides without it.
Law~IV and the disclosure theorems measure error as a variance of the
fundamental.

\paragraph{Conventions.}
\begin{itemize}
\item A \emph{floor} is a lower bound that holds in every equilibrium of
  the stated class. It is not a property of one selected equilibrium.
\item Hypotheses carry fixed names where abbreviated: (IV) instrumental
  value, (TV) true valuation, (SF) self-funding, (IR) participation,
  and (UL) unbundled lots.
\item \emph{Certified} is reserved for an interval enclosure of class C.
  \emph{Proved} without qualification means class A. \emph{Open} means
  unproved.
\item A statement headed \emph{Numerical result} is a computation
  without proof, and one headed \emph{Formal result} is an asymptotic
  expansion without control of the remainder. Neither is counted as
  proved.
\item Logarithms are natural. Inequalities between random variables hold
  almost surely.
\item The benchmark calibration used for certificates is
  \[(a,\Sigma,\sigma_z,k,f)=(0.3,\;1,\;1,\;0.05,\;0.20).\]
\end{itemize}

% front_notation_table.tex : global notation fragment (no preamble).
% Place with \input after Table~\ref{front:tab:notation} in the front matter.
% Needs longtable, array, booktabs and amsmath (all loaded by main.tex).
% Chapter numbers come from \ref, so they follow the include order.
\begingroup
\providecommand{\GNc}[1]{}
\renewcommand{\GNc}[1]{\textit{\ref{#1}}:}
\providecommand{\GNa}{}\renewcommand{\GNa}{\GNc{sec:law}}
\providecommand{\GNb}{}\renewcommand{\GNb}{\GNc{sec:mu}}
\providecommand{\GNs}{}\renewcommand{\GNs}{\GNc{sec:strategic}}
\providecommand{\GNcap}{}\renewcommand{\GNcap}{\GNc{sec:cap}}
\providecommand{\GNt}{}\renewcommand{\GNt}{\GNc{sec:timing}}
\providecommand{\GNm}{}\renewcommand{\GNm}{\GNc{ch:mechanism-fragility}}
\providecommand{\GNj}{}\renewcommand{\GNj}{\GNc{ch:joint}}
\providecommand{\GNbl}{}\renewcommand{\GNbl}{\GNc{ch:beyond-linear}}
\providecommand{\GNng}{}\renewcommand{\GNng}{\GNc{ch:nongaussian}}
\providecommand{\GNdc}{}\renewcommand{\GNdc}{\GNc{ch:dynamic-capacity}}
\providecommand{\GNjm}{}\renewcommand{\GNjm}{\GNc{ch:jumps-marks}}
\providecommand{\GNid}{}\renewcommand{\GNid}{\GNc{ch:identification}}
\providecommand{\GNem}{}\renewcommand{\GNem}{\GNc{ch:empirical}}
\providecommand{\GNpr}{}\renewcommand{\GNpr}{\GNc{ch:prereg}}
\providecommand{\GNln}{}\renewcommand{\GNln}{\GNc{ch:lean-boundary}}
\providecommand{\GNop}{}\renewcommand{\GNop}{\GNc{ch:open-problems}}

\subsection*{Reused letters, chapter by chapter}\label{front:globalnotation}
The italic number before each entry is the chapter. The appendices state their notation where it is used; in Chapter~\ref{ch:dynamic-capacity} the capacity rent function is written $\mathsf r(K)=kK^p$. Within a chapter the
meaning stated in the local section governs. Purely local summation,
sequence and dummy indices are mostly omitted.

\footnotesize
\setlength{\tabcolsep}{4pt}
\renewcommand{\arraystretch}{1.12}
\begin{longtable}{@{}p{0.07\linewidth}>{\raggedright\arraybackslash}p{0.89\linewidth}@{}}
\toprule
Letter & Meaning by chapter\\
\midrule
\endfirsthead
\toprule
Letter & Meaning by chapter (continued)\\
\midrule
\endhead
\bottomrule
\endfoot
$k$ &
\GNa\ index of fills ($a_k$, $p_k$).
\GNb\ sequence index ($H_k$, $V_k$).
\GNs\ research cost per lot.
\GNcap\ capacity rent ($kT$).
\GNt\ capacity rent.
\GNm\ mixture label and index; capacity rent ($k_{\max}$ entry endpoint).
\GNj\ capacity rent.
\GNbl\ research cost; value-function constant $k_t$; moment index.
\GNng\ research cost.
\GNdc\ rent coefficient in $kK^p$.
\GNid\ research cost (one-lot economy) and capacity rent (stationary economy).
\GNln\ capacity rent ($V>2k$).
\GNop\ flow research cost $k_n$; filter gains $k_i$, $k_b$, optimum $k^*$.
\\\addlinespace
$F$ &
\GNa\ public filtration $\mathcal F_t$.
\GNb\ public filtration; transition matrix in the filter recursion.
\GNs\ auxiliary function $F(r)$ of the recursion; distribution function of a cost.
\GNcap\ aggregate fixed charge $Nf$ (fold at $F_c$).
\GNt\ fee functions $F_{\mathrm{flow}}$, $F_{\mathrm{mark}}$, $F=\varphi(\mathcal A)$.
\GNm\ filtrations; forfeiture $F_H$; expansion functions $F_0$, $F_1$.
\GNj\ filtration; aggregate fixed charge $Nf$.
\GNbl\ public filtration.
\GNng\ law of the fundamental.
\GNdc\ aggregate fixed charge.
\GNjm\ filtrations $\mathcal F$, $\mathcal F^Q$.
\GNid\ fold threshold $F_c$.
\GNop\ research-floor $F_n$; lot mark beside lifetime $L$.
Front matter only: filtering leg of the error decomposition, and information spending.
\\\addlinespace
$S$ &
\GNa\ signal variable in an information bound ($P_S$).
\GNb\ observed stock signal $S_t$.
\GNs\ prior variance of the fact (disclosure theorems); sum of gains $S_t=\sum_iA_{i,t}$; residual variance in the variational problem.
\GNcap\ price $S_t$ in the \c{C}etin comparison.
\GNt\ secret uniform audit time.
\GNm\ noise or diffusion variance rate; count $S_N$ of errors; secret audit time.
\GNbl\ posterior variance $S_t$, $S(\tau)$.
\GNng\ posterior variance $S_t$ of the latent variable.
\GNdc\ cost per capacity switch.
\GNjm\ jump sizes; matrices $S=\Gamma+R$ and $S_x$.
\GNpr\ outcome measure $S_i=q_i(1-q_i)$.
\GNop\ excess pricing error $S_t$.
Front matter only: selection leg of the error decomposition.
\\\addlinespace
$T$ &
\GNa\ buyer tolerance $T^I$.
\GNb\ aggregate tolerance $T^I_t$; capacity or constant trading loading.
\GNs\ last date or time index $T>t$ (a time); the mean lot lifetime is written $\bar L$.
\GNcap\ total capacity $\sum_iT_i$.
\GNt\ capacity.
\GNm\ time horizon in the first section; capacity from the second.
\GNj\ total capacity $\sum_iT_i$.
\GNbl\ recursion horizon (a time); monotone map $T\mu$.
\GNdc\ capacity $T_i$; phase durations $T_1$, $T_2$, $T_3$ (times).
\GNjm\ tolerance $T^I$; trading loading.
\GNid\ total rented capacity.
\GNem\ resolution date in $T-24\,$h.
\GNpr\ labels of the trading-friction shock and arm.
\GNln\ tolerance vector.
\GNop\ interarrival time (a time); tolerance $\bar T_n$.
\\\addlinespace
$H$ &
\GNa\ access horizon.
\GNb\ averaging horizon.
\GNs\ value-function coefficient $H_t$; dispersed cost variable of buyer B.
\GNcap\ averaging horizon; the concave envelope functions are written $\mathsf H_B$, $\mathsf H_l$, $\mathsf H_i$.
\GNt\ finite horizon.
\GNm\ entropy $H_t$ (first section); horizon in later sections.
\GNj\ averaging horizon.
\GNbl\ labels of hypotheses (H1), (H2).
\GNng\ pricing function $H(t,y)$.
\GNdc\ horizon.
\GNjm\ horizon.
\GNid\ record length.
\GNem\ null hypothesis $H_0$.
\GNpr\ label of hypothesis H1.
\GNln\ horizon.
\\\addlinespace
$V$ &
\GNa\ comparison variances $V_U$, $V_I$.
\GNb\ posterior or time-averaged error variance.
\GNs\ equilibrium error $f_{n^*}(q)$; mixed-entry limit $V_m(z)$; scaled value $v/\sqrt{\Sigma_0}$.
\GNcap\ error variance; $V_0$, $V_1$, $V_\infty$.
\GNt\ posterior variance path $V_t$.
\GNm\ posterior covariance or variance; variance of the silent-error recursion.
\GNj\ total error variance; floor $V_J(F)$.
\GNbl\ insider value function $V_t(z,d)$; mean error $\bar V$.
\GNng\ mixed-entry limits $V_m(z)$, $V_\infty(z)$.
\GNdc\ error variance.
\GNjm\ time-averaged variance $V_H$.
\GNid\ error variance $V=s+g$.
\GNpr\ mean Brier difference $\bar V$.
\GNop\ filtering variance $V_t$.
\\\addlinespace
$a$ &
\GNa\ volume shares $a_k$.
\GNb\ mean-reversion rate.
\GNs\ recursion coefficients $a_t$, $a_j$; $a=\ln(1/z)$; endpoint of a uniform law.
\GNcap\ mean-reversion rate.
\GNt\ mean-reversion rate.
\GNm\ mean-reversion rate.
\GNj\ mean-reversion rate.
\GNbl\ value-function coefficient $a_t$; exponent $a_n=4(n-1)/n$.
\GNng\ order functions $a_H$, $a_L$.
\GNdc\ mean-reversion rate.
\GNjm\ mean-reversion rate or $\operatorname{tr}A$.
\GNid\ mean-reversion rate.
\GNop\ mean-reversion rate.
\\\addlinespace
$s$ &
\GNa\ subscript of the informed drift.
\GNb\ innovation volatility ($s^2$ variance rate).
\GNs\ batch noise deviation $\sigma\sqrt{\Delta}$; post-report prior variance; $s_n=\sqrt{\bar r_n}$; number of mixers.
\GNcap\ dummy execution flux.
\GNt\ time variable; label of the switched design ($t_s$, $m^s$).
\GNm\ entropy density $s_t=-\log f_t$; volatility scale; elapsed time.
\GNj\ research error variance $s(R)$.
\GNbl\ private signal $s_i$.
\GNng\ batch noise deviation $\sigma\sqrt{\Delta}$.
\GNdc\ reduced-cost argument.
\GNjm\ innovation scale $\operatorname{tr}\Sigma^{1/2}$.
\GNid\ research error variance.
\GNpr\ report variance in $\pi_n=b_n\sqrt{s}$; volatility scale $s_i$.
\GNop\ no-purchase variance $s_n$; lot age; arrival variance increment.
\\\addlinespace
$q$ &
\GNa\ quadratic payoff $q(\theta,z)$; conjugate exponent.
\GNs\ per-auction survival $e^{-\nu\Delta}$.
\GNcap\ $q(V)=A(V)/V$; auxiliary slope in a quadratic bound.
\GNm\ innovation observable $q_t$; test function; probability mass; transaction charge $q_t$.
\GNj\ slope function $\hat q(g)$.
\GNbl\ survival $e^{-\nu\Delta}$.
\GNng\ survival $e^{-\nu\Delta}$.
\GNdc\ $q(V)=A(V)/V$; also a marginal multiplier $q(v)$ and a costate $q$.
\GNid\ survival $e^{-\nu\Delta}$; root $q_N$.
\GNem\ pre-resolution price $q_i$.
\GNpr\ pre-resolution price $q_i$.
\\\addlinespace
$\rho$ &
\GNa\ information gain $\rho_{\mathrm{info}}$.
\GNb\ public record capacity (precision).
\GNs\ function $\rho(s)$ on $(0,1)$; geometric rates $\rho_1$, $\rho_2$; entry probabilities $\rho_j$; a constant exceeding one.
\GNm\ record precision; clock correlation $\rho_c$.
\GNj\ precision required for error $s$, $\rho(s)=A(s)/s^2$; channel precision $\rho_j$.
\GNbl\ pairwise signal correlation.
\GNng\ clock $\rho_t=1-e^{-2\nu t}$.
\GNjm\ record precision; noise correlation in $[-1,1]$.
\GNid\ precision function $\rho(s)$.
\GNem\ rank correlation.
\GNop\ Riccati rate.
Front matter: public record capacity and signal correlation.
\\\addlinespace
$\lambda$ &
\GNb\ diffusion eigenvalues.
\GNs\ price impact $\lambda_t$; welfare penalty weight.
\GNcap\ price impact; $\lambda_C$ (\c{C}etin).
\GNt\ weights on a finite mixture of strategies.
\GNm\ Ville boundary slope; jump intensity; scaling constants.
\GNj\ price impact.
\GNbl\ price impact.
\GNng\ price impact.
\GNdc\ price impact.
\GNjm\ jump intensity.
\GNid\ price impact.
\GNem\ slippage coefficient $\hat\lambda_{1000}$.
\GNln\ allocation vector.
\GNop\ renewal arrival rate.
\\\addlinespace
$\Delta$ &
\GNs\ auction spacing.
\GNcap\ jump operator ($\Delta Y=\Delta X$).
\GNt\ net deviation gain $\Delta_H$.
\GNm\ mean difference $m^+-m^-$; observation delay; batch interval; entropy change $\Delta H$.
\GNbl\ auction spacing.
\GNng\ auction spacing.
\GNjm\ time step.
\GNid\ auction spacing.
\GNpr\ trading interval of the theory.
\\
\end{longtable}
\endgroup

% ======================================================================
\section{Claims ledger}\label{front:ledger}
% ======================================================================

Tables~\ref{front:tab:ledgerA}--\ref{front:tab:ledgerL} list the
principal claims. Each row gives the statement with the conditions under
which it holds, the evidence class, and what is not claimed or remains
open. Scope conditions are part of the statement: a row read without its
conditions is not a claim of this monograph.

\begin{table}[!htbp]
\centering
\footnotesize
\caption{Claims ledger, Laws I--IV.}\label{front:tab:ledgerA}
\begin{tabular}{@{}p{0.11\linewidth}p{0.40\linewidth}p{0.09\linewidth}p{0.31\linewidth}@{}}
\toprule
Result & Statement and scope conditions & Evidence & Not claimed; open \\
\midrule
\FrontCell Law I\\ Theorem M &
\FrontCell Inequality \eqref{front:eq:lawI} under (IV), (TV), (SF), (IR)
when buyers hold date-by-date purchase rights. If quitting forfeits
later access, only the integrated form
$\operatorname{E}\int_0^H T^I_t|\delta_t|^2\,dt\ge
2\operatorname{E}\int_0^H C_t\,dt$ holds. Writing $T^I_t V_t\ge 2C_t$
requires $\mathcal{F}^{\mathrm{pub}}_t$-measurable $T^I_t$ and $C_t$. &
\FrontCell A; algebraic core L &
\FrontCell The CARA-normal exponential equality case is due to
Grossman--Stiglitz and G\^{a}rleanu--Pedersen. The power-utility (CRRA)
divergence bound in incomplete markets is one-sided.
The joint risk and liquidity form is proved given both capacity
premises. The CRRA--R\'enyi--Sibson duality and horse-betting identity are
due to \citet{gollruschendorf2001}, \citet{amendingerbechererschweizer2003}
and \citet{bleulerlapidothpfister2020}. \tabularnewline
\addlinespace[2pt]
\FrontCell Law II\\ Theorem MU &
\FrontCell Bound \eqref{front:eq:lawII} in the Gaussian scope under the
independence premise. Rates: $1/T$ under flow clearing, $1/T^2$ under
stock clearing. The flow bound uses the uniform capacity bound $\bar Q$;
the second moment $\operatorname{E}[T^2]$ may replace it only when $T$ is
deterministic or $\operatorname{Cov}(T^2,|\delta|^2)\le 0$. Limiting
forms hold along one minimising sequence of horizons. &
\FrontCell A; algebraic core L &
\FrontCell The Gaussian trace identity is Mitter--Newton \citeyearpar{mitternewton2005} with
Cauchy--Schwarz and is not claimed. The sharp constant
$(\operatorname{tr}\Sigma^{1/2})^2$ for arbitrary strategies is new to
our knowledge. \tabularnewline
\addlinespace[2pt]
\FrontCell Law III\\ Theorems E, J3, SL &
\FrontCell Under observed entry with $\pi_2<k<\pi_1$: exactly one insider
in every pure-strategy Nash and every sequential subgame-perfect
equilibrium. Strict descent $\pi_{n+1}<\pi_n$ and
$(n+1)\pi_{n+1}<n\pi_n$ for all $n\ge 1$, $\Delta>0$. Normalised
aggregate profit is bounded by $C_2=1.8366090638$ for all $n\ge 2$;
$\sup\pi_3/\pi_2=\sqrt{3/8}$. One-insider unresolved share
$f_1\to\tfrac13$ as $\Delta\to 0$. &
\FrontCell A; descent and $C_2$ L; $\sqrt{3/8}$ C &
\FrontCell The constant $\tfrac13$ follows in one line from \citet[Theorem~3, equation~(10)]{caldenteystacchetti2010} with a constant value;
the qualitative content of Theorem~E is due to \citet{holdensubrahmanyam1992} and \citet{fosterviswanathan1993}. Uniqueness is within the affine Markov class with identically informed insiders; symmetry is proved there.
Under hidden entry only bounds, existence in a capped strategy class
and, for one potential insider and a single auction, existence without
a cap are proved (Table~\ref{front:tab:ledgerF}). \tabularnewline
\addlinespace[2pt]
\FrontCell Law IV\\ Theorem CAP &
\FrontCell $V\ge v^*(F)\ge 2k$ for every constant-capacity (not time-varying) profile
funding $F$, with pre-committed constant capacity, public capacity
information, an ergodic objective and Gaussian noise. Cubic law
$V_1^3=V_0^2V_\infty$; no active equilibrium for $a>0$ and $F>F_c$. With
unequal capacities, equality requires equal $\lambda_i/T_i$ across
active insiders. &
\FrontCell A; algebraic core L &
\FrontCell In the stationary game with committed capacity,
best-response optimality holds against all square-integrable adapted
rates; it fails when capacity may react to the state
(Appendix~\ref{app:law4}). Equilibrium uniqueness is within stationary
linear profiles. Under private-adapted capacity with Bayesian pricing,
the floor is zero: for $a>0$, $V=F/\ell_G+O(F^2)$ by Gaussian bursts
(Theorem~\ref{gf:thm:zero}) and $O(F/\ln(1/F))$ ($a\ge0$, prescribed) by
push decoys (Sections~\ref{cl:sec}, \ref{df:sec};
Tables~\ref{front:tab:ledgerJ}--\ref{front:tab:ledgerL}). \tabularnewline
\bottomrule
\end{tabular}
\end{table}

\begin{table}[!htbp]
\centering
\small
\caption{Claims ledger, disclosure reversal. Setting: one Gaussian fact
with prior variance $S$, a public report leaving variance $s$, an
exponential announcement date, observed entry at cost $k$, auctions
spaced $\Delta$ apart. All rows are conditional on the one-lot
equilibrium in the affine Markov class.}\label{front:tab:ledgerB}
\begin{tabular}{@{}p{0.09\linewidth}p{0.49\linewidth}p{0.10\linewidth}p{0.19\linewidth}@{}}
\toprule
Result & Statement & Evidence & Not claimed; open \\
\midrule
\FrontCell DR0 &
\FrontCell Loss and entry count. With $n$ buyers $D=s\,f_n$, where
$f_0=1$, $f_1\to\tfrac13$ and $f_2=O(\Delta)$ as $\Delta\to 0$. The
count is the step function $n(s)=\#\{i\le M: s>s_i\}$ with thresholds
$s_i=(k/b_i)^2$. &
\FrontCell A; monotone $b_n$ L &
\FrontCell Finite pools, limits of finite pools and infinite pools are
separate statements. \tabularnewline
\addlinespace
\FrontCell DR1 &
\FrontCell A report that improves across $s_2$ removes the second buyer
and raises the loss by $s_2(f_1-f_2)$. As $k\to 0$ and $\Delta\to 0$
jointly, $\limsup\mathcal{R}(S)/S\le\tfrac13$, with $\tfrac13$ approached
when $s_2/S\uparrow 1$. &
\FrontCell A &
\FrontCell $\tfrac13$ is the supremum under $k\to 0$, not an absolute
bound. \tabularnewline
\addlinespace
\FrontCell DR2 &
\FrontCell With dispersed second-buyer cost $\sqrt{\Delta}\,H$,
$H\sim F$ with density $h$, the expected loss tends to
$s\,[1-F(B\sqrt{s})]/3$; a better report raises it exactly where
$x\,h(x)>2[1-F(x)]$, $x=B\sqrt{s}$. &
\FrontCell A; numerical support &
\FrontCell Atomless cost distributions. \tabularnewline
\addlinespace
\FrontCell DR3 &
\FrontCell Two buyers, independent randomised entry, $\pi_2<k<\pi_1$:
exactly three Nash equilibria, two pure and one mixed with
$p=(\pi_1-k)/(\pi_1-\pi_2)$. On the mixed branch $D$ is continuous in
$s$ and the reversal vanishes as $k\to 0$. &
\FrontCell A &
\FrontCell A better report still raises the loss locally; only the size
of the increase vanishes. \tabularnewline
\addlinespace
\FrontCell DR4 &
\FrontCell Finite pool $M\ge 2$: every equilibrium is either a pure
monopoly or a set of $m\in\{2,\dots,M\}$ mixers using a common
probability $p_m$, and every such set is an equilibrium. &
\FrontCell A; numerical support &
\FrontCell An infinite pool is treated only as a limit of finite
pools. \tabularnewline
\addlinespace
\FrontCell DR5 &
\FrontCell Planner's clock with welfare $W=\lambda s f_n+nk$:
$\lim_{\Delta\to 0}W=\lambda s/3+k$ and
$\inf_{\Delta>0}W=2k+c_2k^2(1+o(1))$ as $k\to 0$. Entry at equality is
fixed by a tie-breaking rule or by a premium of order $o(k^2)$, the
cost being an infimum. &
\FrontCell A; parts numerical &
\FrontCell Waiting costs and frictions other than the loss are outside
$W$. \tabularnewline
\addlinespace
\FrontCell DR6 &
\FrontCell Over all parameters and pool sizes
$\sup\mathcal{R}(S)/S=\tfrac23$, approached as $\Delta\downarrow 0$ with
$k\to\sigma\sqrt{S/(2\nu)}$ and not attained at any finite $\Delta>0$. &
\FrontCell A; inputs checked numerically &
\FrontCell The one-period Gaussian benchmark gives $\tfrac12$. \tabularnewline
\bottomrule
\end{tabular}
\end{table}

\begin{table}[!htbp]
\centering
\footnotesize
\caption{Claims ledger, verification timing, mechanism design,
automation, and empirical diagnostics.}\label{front:tab:ledgerC}
\begin{tabular}{@{}p{0.13\linewidth}p{0.43\linewidth}p{0.09\linewidth}p{0.25\linewidth}@{}}
\toprule
Result & Statement and scope conditions & Evidence & Not claimed; open \\
\midrule
\FrontCell Invisibility\\ Theorem A &
\FrontCell In the linear-Gaussian economy, for every bounded
deterministic filter gain keeping shadow variance positive (Lemma~5.8;
and at fixed capacity, every publicly predictable slope with
square-integrable rate, Chapter~\ref{sec:cap}), normalised order flow is
an innovation Brownian motion ($\mathrm{KL}=\mathrm{TV}=0$ against pure
noise). When $\operatorname{E}\int_0^H p_t^2\,dt<\infty$, the public
price cancels from expected profit. &
\FrontCell A; scalar profit inequalities L &
\FrontCell Equilibrium inconspicuousness is \citet{kyle1985} and \citet{back1992}.
Global optimality of time-varying gains is open. \tabularnewline
\addlinespace[2pt]
\FrontCell Verification timing: evidence decay &
\FrontCell Under the posted-gain splice of length $D$ before a terminal
mark ($H-D\ge t_0(v)$, Assumption~5.4),
$\mathrm{TV}(P_s,P_0)\le C_{\mathrm{TV}}e^{-aD}$ (Lemma~5.13; exact
two-sided asymptotics are in Chapter~\ref{ch:jumps-marks}). Leaving rent
at most $\varepsilon H$ requires
$z\ge C_{\mathrm{TV}}^{-1}e^{aD}[G(v)-\varepsilon-O((1+D)/H)]$
(Corollary~5.15), and for $C\ge C_{\mathrm{flow}}(v)$, fixed $z\ge0$,
$\lim_{H\to\infty}R_H(v,C,z)=G(v)$ (Theorem~5.14). &
\FrontCell A; algebraic core L &
\FrontCell A necessary condition on $z$ only; no sufficient funded mark
sanction is constructed. The first-order value of a secret-date mark
under a split budget is proved for deterministic gains
(Theorem~\ref{ha:thm:unif}); flow-adapted gains are open. \tabularnewline
\addlinespace[2pt]
\FrontCell Verification timing: finite horizon &
\FrontCell At the benchmark calibration, $H=160$ is the smallest integer
horizon for which deterrence over the Hardy class
$H^2(\mathbf{C}_+)$ of deviations is certified (outer bound at most
$-1.58492297383659\times 10^{-10}$). At $H=159$ the enclosure has upper
endpoint $+1.03010751307057\times 10^{-9}>0$ and is undecided. &
\FrontCell C; zero-shift step L &
\FrontCell Not a proof that deterrence fails for $H<160$, and not a
statement at other calibrations. \tabularnewline
\addlinespace[2pt]
\FrontCell Mechanism design: converse &
\FrontCell Batch auctions with spacing $\Delta$ and a price frozen
between clearings: with $\mathcal{A}(u)=(1-e^{-u})/u$,
$V_F=M+(M-v_p(\Delta))(1-2\mathcal{A}(a\Delta))$. Monotonicity in
$\Delta$ fails beyond the unique positive root
$u_c=1.59362426\ldots$ of $\mathcal{A}(u)=\tfrac12$. For informative
nondecreasing $v_p$ the infimum lies at zero spacing. &
\FrontCell A; C &
\FrontCell The non-monotonicity concerns frozen quotes only; the
propagated-quote error $V_P$ is monotone when $v_p$ is. \tabularnewline
\addlinespace[2pt]
\FrontCell Duty-cycle fragility &
\FrontCell Duty-cycle benchmark for a desk that trades in bursts: with
$p(L)=(1-b)+r/L$ and
$V(L)=v\,p(L)+\tfrac{S}{2}(1-p(L))^2L$ on $L\ge r/b$, the unique
minimiser is $L^*=\sqrt{r^2+2vr/S}\,/\,b$, with
$V(L^*)=v(1-b)+Sb\bigl(\sqrt{r^2+2vr/S}-r\bigr)<v$. &
\FrontCell A &
\FrontCell A benchmark and scaling law. Prior work establishes fragility
from correlated algorithmic rules \citep{kleinbergraghavan2021};
endogenous clock correlation is open. \tabularnewline
\addlinespace[2pt]
\FrontCell Empirical diagnostics &
\FrontCell Three settings: 1,521 Kalshi events, 321 matched Polymarket
events, shareholder reports (SEC Form N-CSR) of 205 mutual-fund trusts.
Deterministic benchmark linkage reaches $90.32\%$ of broad rows
($10{,}557/11{,}688$) and $76.66\%$ of style rows ($6{,}693/8{,}731$),
below the gates of $95\%$ and $90\%$, so the gate is not met. Of
eight worst-case \citep{manski1990} intervals for the within-fund fee
slope ($[P_5,P_{95}]$ support), one lies strictly below zero
($[-1.6311,\,-0.0595]$, broad bond-only, ten years); seven contain
zero. &
\FrontCell E &
\FrontCell Descriptive only. Sign results under added linkage
restrictions are not headline claims. \tabularnewline
\bottomrule
\end{tabular}
\end{table}

\begin{table}[!htbp]
\centering
\footnotesize
\caption{Claims ledger, extensions. Targeted literature search for the main
results of each row, except the improved binary duopoly exponent and the
two-auction exact binary result, for which no separate search was made;
prior work is attributed in the chapters; no independent
review.}\label{front:tab:ledgerD}
\begin{tabular}{@{}p{0.13\linewidth}p{0.41\linewidth}p{0.10\linewidth}p{0.26\linewidth}@{}}
\toprule
Result & Statement and scope conditions & Evidence & Not claimed; open \\
\midrule
\FrontCell Joint Budget Law &
\FrontCell For every regular solvent profile,
$V\ge s(R)+2k/(1-(Nf+\chi R)/c(V))^2$; the joint floor exceeds
$V_{\mathrm I}+V_{\mathrm{IV}}$, and for $a=0$ by at most the factor
$y_\star$, the root in $(1,\infty)$ of $y^3=(y^2-1)^2$ (sharp). Gaussian Ornstein--Uhlenbeck
fundamental, linear research cost, constant capacities, long-run
averages. &
\FrontCell A; algebraic core L; numerical checks &
\FrontCell Equilibrium part: stationary linear profiles and one common
report. The constant $y_\star$ is proved for $a=0$ and continuous
trading only. A targeted search found no prior statement of the
theorem; a targeted web search found no prior statement for
Section~\ref{mod:fl}. \tabularnewline
\addlinespace
\FrontCell Beyond Linear &
\FrontCell Signal correlation $\rho<1$: unique discrete equilibrium in the
symmetric linear class for every $\Delta>0$, convergence to the
continuous-time closed forms, one-insider error $1-2\rho/3$; rent in
closed form and rent descent
$\sqrt{n+1}\,\pi_{n+1}^c<\sqrt n\,\pi_n^c$ for all $n$; the
zero-cost iterated limits fail to commute at $\rho=1$ only. Linear best
response to a linear profile. First-order rigidity of the one-shot game
and local uniqueness in a weighted \(C^2\) ball, of radius \(0.10\)
(\(n=1\)), \(0.045\) (\(n=2\)), down to \(0.0026\) (\(n=10\)), the
radii computer-assisted
(Appendix~\ref{app:nonlinear_uniqueness}). &
\FrontCell A; parts L, numerical &
\FrontCell Rent descent is proved in continuous time for all $n$ and
$\rho<1$, and in discrete time for $\Delta<\Delta_0(N,\rho)$; at a
given $\Delta>0$ it is numerical, as is the crossover near the corner.
Global uniqueness beyond the linear class is open. The continuous-time
closed form and rent formula follow from
\citet[Theorem~1, Corollaries~1 and~3]{backcaowillard2000} under
$t=1-e^{-2\nu T}$. Fixed-horizon counterpart: \citet{choilarsen2026};
concurrent correlated-signal quadratic-cost model:
\citet{armiliocampicetin2026}.
\tabularnewline
\addlinespace
\FrontCell Outside Gaussianity &
\FrontCell One-insider continuous-time limit for an arbitrary law:
rent $\kappa G_{\max}$ with $\kappa\le1$, error $\phi^*\ge\tfrac13$,
equalities only for the normal law. Binary one-shot rent descent. At
$\Delta>0$: explicit exact-pricing $\varepsilon$-equilibria with rent
and error within $4\nu\Delta$ and $5\nu\Delta$ of the limits (the
latter for $\nu\Delta\le\tfrac1{10}$). Sharp bounds on $\kappa$,
$\phi^*$ over symmetric laws. &
\FrontCell A; bounds L; formal; numerical &
\FrontCell Binary dynamic equilibria for $n\ge2$ are numerical and
existence is open. Duopoly rate $\Delta^{1/3}$ is formal; proved:
information bound, conditional $O(\Delta^{1/6})$, and constant-signal
fourth-order balance. For $n=1$, the $\Delta\to0$ limit is proved for
$\varepsilon$-equilibria ($\varepsilon=O(\Delta)$); exact discrete
existence holds for the binary law at $T=1$ (all beliefs) and capped
$T=2$ (Theorems~\ref{be:thm:last}, \ref{be:thm:two}). Continuous-time
existence and binary rent: \citet{cetin2018,backbaruch2004}. \tabularnewline
\bottomrule
\end{tabular}
\end{table}

\begin{table}[!htbp]
\centering
\footnotesize
\caption{Claims ledger, extensions (continued). Targeted literature search
for the main results of each row; prior work is attributed in the chapters;
no independent review.}\label{front:tab:ledgerE}
\begin{tabular}{@{}p{0.13\linewidth}p{0.41\linewidth}p{0.10\linewidth}p{0.26\linewidth}@{}}
\toprule
Result & Statement and scope conditions & Evidence & Not claimed; open \\
\midrule
\FrontCell Identification &
\FrontCell Public prices and flow identify $(a,\sigma_z,\lambda)$ and no
cost parameter; further records give point or set identification. &
\FrontCell A; algebra L &
\FrontCell Population statements inside the model class; no estimator, no
data. Entry bounds and the two-anchor formula are known principles; a
targeted search found no prior statement of the other results. \tabularnewline
\addlinespace
\FrontCell Dynamic Law IV &
\FrontCell Committed schedules and adjustment costs keep $F_c$, $V_1$
and the fold; the minimum solvent average variance falls to
$F/\ell_t$, so the floor $2k$ fails; contingent capacity raises the
threshold. &
\FrontCell A; numerical checks &
\FrontCell The static floor is restored under constant capacity only
within the Gaussian linear class. Exact frontier for finite adjustment
or switching cost is open. \tabularnewline
\addlinespace
\FrontCell Jumps &
\FrontCell With independent jumps the diffusion floor survives; for
compound Poisson jumps an entropy-power term is added; jump variance is
not part of the universal floor. &
\FrontCell A; deterministic core L &
\FrontCell Filter regularity is proved for constant-loading linear
channels and Gaussian-convolved initial laws under finite jump variance,
including pure jumps (Section~\ref{sec:filter-regularity}); it is also
proved for bounded nonlinear order flow with public feedback when the
state has a Brownian component and no jumps
(Appendix~\ref{app:filter_reg}). Without jumps it is proved for the
linear rule with a history-dependent, possibly unbounded loading
(Theorem~\ref{lf:T:reg}). It remains an assumption for a
history-dependent loading or a nonlinear channel combined with jumps,
for mixed linear and nonlinear channels and for infinite-activity
jumps.
Trading-triggered jumps and jump announcements are outside scope;
sharpness at a fixed rate is open. \tabularnewline
\addlinespace
\FrontCell Multi-Mark Timing &
\FrontCell Exact divergence for two correlated delayed marks after one
deviation episode; $\mathrm{TV}\sim (s\sqrt K/\pi)e^{-aD_1}$;
necessary mark budget and precision allocation. &
\FrontCell A; numerical checks &
\FrontCell Necessary conditions only; repeated deviation not
treated. \tabularnewline
\bottomrule
\end{tabular}
\end{table}

\begingroup\footnotesize\setlength{\LTcapwidth}{\linewidth}
\begin{longtable}{@{}p{0.13\linewidth}p{0.42\linewidth}p{0.10\linewidth}p{0.24\linewidth}@{}}
\caption{Claims ledger, final sections of Chapters~\ref{ch:joint},
\ref{ch:beyond-linear} and~\ref{ch:nongaussian} and
Appendices~\ref{app:hidden_entry} and~\ref{app:delta_cs}. Targeted literature
search for the main results of each row; prior work is attributed in the
chapters and appendices; no independent
review.}\label{front:tab:ledgerF}\\
\toprule
Result & Statement and scope conditions & Evidence & Not claimed; open \\
\midrule
\endfirsthead
\toprule
Result & Statement and scope conditions & Evidence & Not claimed; open \\
\midrule
\endhead
\bottomrule
\endfoot
\FrontCell Four laws in one economy (Section~\ref{mod:fl}) &
\FrontCell Budget identity for batch auctions with research, capacity
and a deadline (Theorem~\ref{fl:thm:A}); for $a=0$ and continuous
trading the joint floor is at most $y_\star(V_{\mathrm I}+V_{\mathrm{IV}})$,
$y_\star=1.9051661\ldots$ ($\sqrt{y_\star}$ the second smallest Pisot
number), attained (Theorem~\ref{fl:thm:C}). &
\FrontCell A; algebra of the constant L &
\FrontCell No analogue of $y_\star$ for $a>0$ or $\Delta>0$. Sharpness of
the budget bound with prior error above the long-run error is open. All
floors of Section~\ref{mod:fl} are solvency bounds;
Sections~\ref{mod:jbs} and~\ref{jmc:sec} solve the seasoned batch
equilibrium in the symmetric linear class and compute an unseasoned
equilibrium path with all four costs active; Section~\ref{ji:sec}
proves existence for the transition system and states when its
solutions are equilibria. \tabularnewline
\addlinespace
\FrontCell Rent descent (Section~\ref{mod:rd}) &
\FrontCell For signal correlation $\rho\in(0,1)$ the continuous-time
rent equals the incomplete-gamma formula of
\citet[Corollary~3]{backcaowillard2000} under $t=1-e^{-2\nu T}$ and
obeys $\sqrt{n+1}\,\pi_{n+1}^c<\sqrt n\,\pi_n^c$ for every $n\ge1$
(Theorems~\ref{rd:thm:closed} and~\ref{rd:thm:descent}). &
\FrontCell A &
\FrontCell Discrete descent at a given $\Delta>0$ and a lower bound on
the threshold $\Delta_0(N,\rho)$ are open. Symmetric linear class
only. Aggregate-profit descent is noted numerically in Table~I of
\citet{backcaowillard2000}; no proof was found there. \tabularnewline
\addlinespace
\FrontCell Monopoly laws (Section~\ref{mod:md}) &
\FrontCell For symmetric laws: bounds on the residual error at a given
rent factor $\kappa$, on $\kappa$ and $\phi^*$ at a given first absolute
moment, and at kurtosis between $1$ and $3$
(Theorems~\ref{md:thm:kappa}, \ref{md:thm:km}, \ref{md:thm:phim}
and~\ref{md:thm:kurt}). &
\FrontCell A &
\FrontCell The infimum of $\phi^*$ at $\kappa^2<\tfrac35$ and bounds
without symmetry are open. The two-point constants are those of
\citet{backbaruch2004}. \tabularnewline
\addlinespace
\FrontCell Hidden entry (Appendix~\ref{app:hidden_entry}) &
\FrontCell For every pool, every $\Delta>0$ and all admissible
strategies: $\Pi/G_{\max}\le\Phi(1-\bar V)$, with $\Phi\le1$ and equality
only at $\bar V=\tfrac13$; no-entry is never an equilibrium; in every
equilibrium $\operatorname{E}[n]\,k<G_{\max}$ and
$\bar V\ge V_{\min}(k/G_{\max})>0$. For two potential insiders a
symmetric equilibrium exists when orders and deviations lie in a compact
class of capped Lipschitz strategies (Theorems~\ref{he:thm:frontier},
\ref{he:thm:nopure}, \ref{he:thm:entry}, \ref{he:thm:floor}
and~\ref{dh2:thm:exist}). For one potential insider and a single
auction a trading equilibrium in unrestricted order functions exists for
every entry probability (Theorem~\ref{hu:thm:one}). In symmetric
entry-rational profiles of a pool $N$,
$\bar V\ge L_N(z)\ge(1-p_{\max}(z;N))^N$, which for $N=2$ and
$z>\tfrac12$ equals $\bigl((4z^2-1)/(4z^2+1)\bigr)^2$
(Corollary~\ref{hu:cor:floor}). &
\FrontCell A; algebra of $\Phi$ and $V_{\min}$ L; numerical &
\FrontCell Existence in unrestricted strategies for two or more potential
insiders, for more than one auction and at a prescribed cost,
uniqueness, the limit of the error as $\Delta\to0$ and the comparison
with observable mixed entry are open. The values of $L_N$ and the
thresholds $0.743$ ($N=2$) and $0.662$ ($N=3$) above which it exceeds
$\tfrac13$ are numerical evaluations. Deterministic counts are excluded in the linear class
only. The floor is not shown to be sharp. Poisson pool follows
\citet{myerson1998}; related uncertain-presence models include
\citet{backcrottyli2018}, \citet{chakrabortyyilmaz2004jet} and
\citet{rossitinn2021}. \tabularnewline
\addlinespace
\FrontCell Auction interval (Appendix~\ref{app:delta_cs}) &
\FrontCell $\pi_1(\Delta)$ strictly decreasing; $\pi_n(\Delta)$,
$n\ge2$, strictly unimodal with peak at $\nu\Delta<\tfrac12$; $f_n$
strictly increasing in $\Delta$; signed effect of a longer interval on
the error; identification of the count and the rent curves from moments
observed before the change (Theorems~\ref{cs:thm:rent-shape},
\ref{cs:thm:cs}, \ref{cs:thm:ident} and~\ref{cs:thm:filter}). &
\FrontCell A; monopoly part L; two constant orderings C &
\FrontCell Two cases of duplication are not signed. Population moments
only. Tick size enters through two assumptions that are not theorems
(Corollary~\ref{cs:cor:tick}); no model with a discrete price grid.
\tabularnewline
\end{longtable}
\endgroup

\begingroup\footnotesize\setlength{\LTcapwidth}{\linewidth}
\begin{longtable}{@{}p{0.13\linewidth}p{0.42\linewidth}p{0.10\linewidth}p{0.24\linewidth}@{}}
\caption{Claims ledger,
Appendices~\ref{app:nonlinear_uniqueness}--\ref{app:complements}.
Targeted literature search for the main results of each row. No
separate search was made for the following additions: the improved
binary exponent and the exact discrete one- and two-auction binary
results (non-Gaussian limits), the sharpened transfer constant (secret
audit date), and the complements other than the multi-asset equilibria
and the count law for policy iteration. No independent
review.}\label{front:tab:ledgerG}\\
\toprule
Result & Statement and scope conditions & Evidence & Not claimed; open \\
\midrule
\endfirsthead
\toprule
Result & Statement and scope conditions & Evidence & Not claimed; open \\
\midrule
\endhead
\bottomrule
\endfoot
\FrontCell Local uniqueness (Appendix~\ref{app:nonlinear_uniqueness}) &
\FrontCell One-shot game, $n\ge1$ (new local theorem targets $n\ge2$;
global uniqueness for $n=1$ is
\citealp{mclennan2017,monteirotourky2026}): the linearized equilibrium operator
has two bands in the Hermite basis, and the linear equilibrium is the
only symmetric pure-strategy equilibrium in a ball of a weighted $C^2$
norm with explicit radius ($5.4\times10^{-6}$ for $n=2$)
(Theorems~\ref{nu:thm:hermite-bidiag} and~\ref{nu:thm:main}), and in the
closed ball of the same norm of radius $0.10$, $0.045$, $0.025$, $0.016$,
$0.011$, $0.008$, $0.0044$, $0.0026$ for $n=1,2,3,4,5,6,8,10$
(Theorems~\ref{mr:thm:criterion} and~\ref{mr:thm:radii}). For $n\ge2$
every symmetric equilibrium has noise-trader loss strictly below the
universal bound $\tfrac12$, and every continuous symmetric equilibrium
satisfies $\Gamma^2(\mathbb{E}\Psi^2)^{(n-1)/(n+1)}\ge n^{2n/(n+1)}/(n+1)^2$
with equality only at the linear one (Proposition~\ref{mt:prop:nosat},
Theorem~\ref{mt:thm:main}). &
\FrontCell A; small radii evaluated in double precision; large radii
computer-assisted (floating point with outward inflation, not interval
arithmetic); numerical search for nonlinear equilibria &
\FrontCell Global uniqueness for $n\ge2$ (equivalent to an unproved
moment inequality, Corollary~\ref{mt:cor:equiv}; numerical evidence
only). A two-point Lipschitz estimate on the larger ball. Nothing outside that ball: perturbations that grow at
infinity, neighbourhoods in $L^2$ or Sobolev norms, asymmetric and mixed
profiles. For the dynamic game: restricted classes only. With one insider these are
smooth Markov pricing rules that support a classical value function in
continuous time (Theorem~\ref{dn:thm:unique}) and three discrete-time
classes (Section~\ref{dn:sec:dt}); pricing rules that depend on the path of
the order flow, non-classical value functions, and every class beyond
Proposition~\ref{nu:thm:levy-cramer} for $n\ge2$ are open. \tabularnewline
\addlinespace
\FrontCell Non-Gaussian limits (Appendix~\ref{app:nongaussian_limits}) &
\FrontCell One insider, any law of finite variance, any $\Delta>0$: an
explicit profile with exact Bayesian pricing is an
$\varepsilon$-equilibrium with
$\varepsilon\le4\nu\Delta\,\kappa G_{\max}$
(Theorem~\ref{n1:thm:main}). Binary game:
$\pi_n\le(\sigma/n)\sqrt{2\ln2\,f_n/\nu}$ for every profile that is a
function of type and public history (Corollary~\ref{br:cor:pif}).
Binary duopoly: $\pi_2=O(\Delta^{1/6})$ for every symmetric Markov
equilibrium that satisfies two one-sided hypotheses
(Corollary~\ref{bd:cor:A}); for a constant signal size $d$ the common
marginal incentive of the two types is
$d^{2}S_2+(1-q)d^{-4}S_e$ up to an explicit remainder
(Theorem~\ref{bd:thm:B}), no equilibrium has a constant $d\le0.2$
(Corollary~\ref{bd:cor:noflat}), and the constant-signal family has
rent $0.88009\,(1-q)^{-1/6}(1+O((1-q)^{1/3}))$
(Corollary~\ref{bd:cor:frozenlaw}). Binary one-insider game at fixed
$\Delta>0$: unique pure equilibrium in closed form at the last auction
for every belief, exact equilibrium for two auctions with a
first-auction position limit, and $\varepsilon\to0$ stability
(Theorems~\ref{be:thm:last} and~\ref{be:thm:two},
Propositions~\ref{be:prop:closed}--\ref{be:prop:strong}). &
\FrontCell A; formal; numerical &
\FrontCell Existence of exact discrete equilibria for $T\ge3$, the
infinite horizon, uncapped $T=2$ and general non-Gaussian laws, and
convergence of exact equilibria as $\Delta\to0$ (weak continuity of the
Bayes map fails, Proposition~\ref{be:prop:weak}; backward induction
reduces to (O1)--(O3) of Remark~\ref{be:rem:obst}). The
duopoly rate $\Delta^{1/3}$ is a formal expansion for equilibria; the
proved bound $O(\Delta^{1/6})$ assumes existence and two one-sided
hypotheses, which are verified on a computed branch only. The
constant-signal profiles are not equilibria; the step to equilibria is
a linear-response estimate that is numerical
(Proposition~\ref{bd:prop:reduction}). The constants of
Corollary~\ref{bd:cor:frozenlaw} use quadrature values of three
integrals. \tabularnewline
\addlinespace
\FrontCell Law IV, all deviations (Appendix~\ref{app:law4}) &
\FrontCell With capacity committed at time zero the stationary linear
profile is optimal against every adapted order rate and is the only
stationary linear equilibrium; a capacity that reacts to the pricing
error raises the payoff by $(1-\sqrt{2/\pi})\,b_i\sqrt{2kV_N}$. The
concavification of the continuum bound holds for all parameters, and the
concave storage certificate holds analytically for all
$\theta\in[0,1)$ and kinked
$\beta\in(\sqrt{1-\theta},\,\beta^\dagger(\theta)]$
(Theorems~\ref{ad:thm:A}, \ref{ad:thm:B}, \ref{fr2:T:conc}
and~\ref{fr2:T:sharp}, Proposition~\ref{ad:prop:reactive}). &
\FrontCell A; numerical &
\FrontCell Equilibria outside the stationary linear class (the best
response with reactive capacity against a linear price rule is the
barrier policy of Theorem~\ref{la:thm:br} in Section~\ref{la:sec:od};
the equilibrium pairing that policy with its own Bayesian price remains
open); schedules with uncountably many
values. For the concave storage certificate, the case
$\beta>\beta^\dagger(\theta)$ with a larger entropy coefficient and the
stochastic-filter verification remain open. \tabularnewline
\addlinespace
\FrontCell Secret audit date (Appendix~\ref{app:secret_audit}) &
\FrontCell Single-bond problem under Assumption~5.4: minimax equality and
an optimal bond at every finite horizon; the limit
$\mathfrak D_\infty(v,C)$ of the deterrence gain exists, is negative at
$C=0$ and positive for $C>C_{\mathrm{flow}}(v)$
(Theorems~\ref{sa:thm:duality}, \ref{ml:thm:limit}, \ref{ml:thm:zero}
and~\ref{sa:thm:small}). A lower bound on the limit from a
two-account bond, for all parameters (Theorem~\ref{ob:thm:main}); at
the benchmark its right-hand side is certified in outward-rounded
interval arithmetic to be at least $0.0073977$, taking
Theorem~\ref{ob:thm:main} as given (Certificate~\ref{ob:num:bench}). &
\FrontCell A; C; numerical &
\FrontCell The value of $\mathfrak D_\infty(v,C)$ for $C>0$; an explicit
optimal bond; the reverse rate of convergence in the horizon. The
forward transfer $\mathfrak D_\infty\ge\mathfrak D_h-\mathsf
K_{\mathrm{tr}}/h$ is proved with a constant of about $1.1$ at the
benchmark in floating point (Theorem~\ref{tk:thm:main}); no
finite-horizon value $\mathfrak D_h$ has been computed, so it gives no
new bound on the limit. The earlier analytic
bounds differ by a factor of five to ten at the benchmark; the
two-account lower bound $0.0073977$ narrows the certified bracket ratio
from $2.27$ (Certificate~5.22) to $1.485$. A bound at a finite horizon
and a comparison step restricted to adapted deviations are open
(Remark~\ref{ob:rem:status}). \tabularnewline
\addlinespace
\FrontCell Filter regularity (Appendix~\ref{app:filter_reg}) &
\FrontCell Scalar state with a Brownian component, no jumps, bounded
order-flow drift with bounded derivatives and public feedback: the
regular filter assumption and the pathwise entropy balance hold
(Theorems~\ref{fr1:T:reg} and~\ref{fr1:T:bal}). Scalar linear state
with $S\ge0$, no jumps, initial law $\Gamma_0*N(0,v_0)$ with $v_0>0$ and
$\Gamma_0$ of Gaussian tails, linear rule
$\mathsf T_t(\mu_t-p_t)$ with history-dependent loading and price
that are square integrable in time on almost every path: the filter is
a Gaussian convolution with a Riccati variance, and the regular filter
assumption, the pathwise balance and the Ville inequality hold
(Theorems~\ref{lf:T:rep} and~\ref{lf:T:reg}); the balance holds in
expectation under $\operatorname{E}\int_0^T|c_t|^2(1+V_t)\,dt<\infty$,
in particular for bounded loadings (Theorem~\ref{lf:T:exp},
Corollary~\ref{lf:C:bdd}). The closed loop with the Bayesian price
exists for a bounded loading and a Gaussian prior
(Proposition~\ref{lf:P:loop}). &
\FrontCell A &
\FrontCell The sum of a linear and a bounded nonlinear channel; jumps
with a history-dependent loading or a nonlinear channel; nonlinear
channels with zero diffusion; mixing laws without Gaussian tails under
a history-dependent loading; the vector case. Existence of the closed
loop with the Bayesian price for unbounded loadings, non-Gaussian
priors and bounded nonlinear rules. \tabularnewline
\addlinespace
\FrontCell Supplement (Appendix~\ref{app:supplement}) &
\FrontCell Secret uniform audit date with a split budget and
deterministic gains: the mark has first-order value $M(v)z$, limit in
the horizon first (Theorem~\ref{ha:thm:unif}). Multi-asset noisy
rational expectations: a continuum of discontinuous partially revealing
equilibria; none is fully revealing (Theorems~\ref{ha:thm:cut},
\ref{ha:thm:cutlarge} and~\ref{ha:thm:fr}). &
\FrontCell A; C; E &
\FrontCell No bound at a fixed positive sanction; gains adapted to order
flow. The certified nonlinear margin is for the stationary problem and
the first-order value $7.7712$ is not a threshold. \tabularnewline
\addlinespace
\FrontCell Further results, second group
(Appendix~\ref{app:complements}) &
\FrontCell Causal variance at or below the recommended level cannot
pay; smoothing variance can be lowered at a gain
(Theorem~\ref{cb:thm:causal}, Corollary~\ref{cb:cor:deflation}). Kyle
policy iteration: $2^N$ fixed points, transfer form of the Jacobian,
and $U=J_{++}$ for runs of at most $25$
(Proposition~\ref{cb:prop:fp}, Theorems~\ref{cb:thm:det}
and~\ref{cb:thm:count}). Error time at most $2L/k+O(1)$ with one-sided
decoys, infinite for a one-point window under strong feedback
(Theorems~\ref{cb:thm:decoy} and~\ref{cb:thm:inf}). Exact first-order
sanction ceiling (Theorem~\ref{cb:thm:ceil}). &
\FrontCell A; C &
\FrontCell The count for longer runs. The learning floors rest on an
assumed sandwich. $Z^\ast=226.13$ is a floating-point first-order
value and not a threshold. \tabularnewline
\addlinespace
\FrontCell Further supplement (Appendix~\ref{app:complements}) &
\FrontCell Two-state fundamental, privately adapted capacity: least
variance $C_WF^2/\ln(1/F)$ at profit $F$
(Theorem~\ref{ca:thm:tele}). Capacity ceiling $B$: excess variance of
order $B^{-1/2}$ with explicit constant (Theorem~\ref{ca:thm:ceiling}).
Observed capacities, $a=0$: unique symmetric equilibrium, variance
ratio $1+1/(2N(N-1))$ (Theorem~\ref{ca:thm:obs}). Scalar
Ornstein--Uhlenbeck state: Law~II under causal feedback without filter
regularity (Theorem~\ref{ca:thm:ent}). Contagion through capacity
synergy: exact condition (Theorem~\ref{ca:thm:synergy}). &
\FrontCell A &
\FrontCell A lower bound on the order of the least variance for a Gaussian
fundamental (the floor is zero, Theorem~\ref{gf:thm:zero}); matching
constructions for more than two states; switching points at a finite
ceiling; asymmetric capacity-stage equilibria for $N\ge3$; the vector
and pathwise forms of the Law~II statement; cross-asset strategies. The
welfare criterion is an assumption. \tabularnewline
\end{longtable}
\endgroup

\begingroup\footnotesize\setlength{\LTcapwidth}{\linewidth}
\begin{longtable}{@{}p{0.13\linewidth}p{0.42\linewidth}p{0.10\linewidth}p{0.24\linewidth}@{}}
\caption{Claims ledger, sections added in Edition v36.0
(Sections~\ref{lp:sec}, \ref{hf:sec}, \ref{la:sec:od}
and~\ref{mod:jbs}, updated with the certified enclosures of
Certificate~\ref{hf:cert:poisson}). N marks
numbers obtained by floating-point or multiprecision computation
without an interval certificate. Each section was read once by a second
automated reader, which reported no error in a statement and whose
corrections of hypotheses and wording are incorporated. Targeted
literature search only. No independent human
review.}\label{front:tab:ledgerH}\\
\toprule
Result & Statement and scope conditions & Evidence & Not claimed; open \\
\midrule
\endfirsthead
\toprule
Result & Statement and scope conditions & Evidence & Not claimed; open \\
\midrule
\endhead
\bottomrule
\endfoot
\FrontCell Law~I from primitives (Section~\ref{lp:sec}) &
\FrontCell One buyer, risk tolerance $\tau$, forecast increment
$\Delta$ in units of informed risk. The bound
$V_{\mathrm{info}}\le\tfrac\tau2\operatorname{E}|\Delta|^2$ is an
identity for the unconstrained quadratic objective and an inequality
under closed convex constraints (Theorem~\ref{lp:thm:quad}). Exponential
utility, conditionally Gaussian payoff: exact variational fee
(Theorem~\ref{lp:thm:cara}); $\tfrac\tau2\log\det(I+\Omega)$ for
Gaussian signals (Corollary~\ref{lp:cor:gauss}). Smooth utility at
horizon $h$: the bound holds up to an explicit term of order $h^{3/2}$
and remainder $Kh^2$ (Theorem~\ref{lp:thm:smooth}). Failures: ratio
$2.20$ in the crash-warning example (Example~\ref{lp:ex:crash}); for
logarithmic utility in a complete market the supremum of the ratio is
exactly $2$ against public risk (Theorem~\ref{lp:thm:log}) and infinite
against informed risk (Remark~\ref{lp:rem:logunits}); exposure news adds
$H=\operatorname{E}|\gamma|^2/(2\tau)-\operatorname{E}[\delta\cdot\gamma]$
in the quadratic class (Theorem~\ref{lp:thm:hedge}). &
\FrontCell A; examples N &
\FrontCell Law~I is not a theorem for all preferences. The Gaussian
exponential fee is that of Grossman--Stiglitz; the divergence and
Fisher bounds are standard. The symmetric binary inequality of
Example~\ref{lp:ex:binary} is proved in Proposition~\ref{lv:prop:bin}.
No general bound for
state-dependent variance or for non-Gaussian exposure news under
exponential utility. \tabularnewline
\addlinespace
\FrontCell Hidden-entry floor (Section~\ref{hf:sec}) &
\FrontCell Random-deadline auction, entry at cost $k$ not observed by
the market maker and independent of value and noise, $z=k/G_{\max}$.
Every entry-rational profile, with any pool, any strategies and any
$\Delta>0$, has normalized error at least $L_*(z)$, where
$L_*(z)=1-\mathcal H_*/z^2$ for $z\ge e_*=0.969013$ and
$\mathcal H_*=0.727888$ (Theorem~\ref{hf:thm:floor}). Certified:
$L_*(1)=0.272111629690494271$, $L_*(z)\ge\tfrac13$ for
$z\ge z_{1/3}=1.044907917217712823$ (Corollary~\ref{hf:cor:third}), and
$L_\infty(1)\in[0.611575234269656379,\,0.611575234269656381]$, so
$L_\infty(1)>0.611$ (Certificate~\ref{hf:cert:poisson});
$L_*>V_{\min}$ everywhere (Proposition~\ref{hf:prop:vmin}). Symmetric
pools: $L_*=L_1\le L_2\le\dots\le L_\infty$
(Proposition~\ref{hf:prop:pool}). &
\FrontCell A; $\mathcal H_*$, $L_*(1)$, $z_{1/3}$, $L_\infty(1)$ C;
other table cells N &
\FrontCell Existence of an equilibrium for two or more potential
insiders without a cap; the limit of the error as $\Delta\to0$;
whether $\tfrac13$ is exceeded for $z<1.0449$ without symmetry;
attainment of $L_*$ and $L_N$. Other cells of Table~\ref{hf:tab:floors}
are grid evaluations without interval certificates.
\tabularnewline
\addlinespace
\FrontCell Law~IV with capacity on demand (Section~\ref{la:sec:od}) &
\FrontCell Stationary Gaussian market, $a>0$, $2k<V_0$, cost
$\sqrt{2k}\,|x|$ after optimal renting. For every capacity technology
$\Pi\le\sigma_z\sqrt{\Sigma-2aV}$, and the least solvent variance jumps
by at least $V_0\mathfrak F^2/(\sigma_z^2\Sigma)$ at the largest
sustainable charge $\mathfrak F$ (Theorem~\ref{la:thm:univ}). Best
reply to a linear price: reflection at a barrier $L^*$, value
$\Gamma^{\mathrm{od}}$ in closed form up to one root
(Theorem~\ref{la:thm:br}); benchmark $L^*=1.4231$,
$\Gamma^{\mathrm{od}}=0.5747$ against $0.3922$ committed. Posteriors of
deterministic shape, $a>0$: the fold holds exactly with $k\to2k/\pi$,
$V_1^3=(4k/\pi)V_0^2$ (Theorem~\ref{la:thm:gauss}). Brownian
fundamental: exact non-Gaussian profiles with surplus
$\sigma_z\sqrt\Sigma\,(1-\sqrt{2k}\int|\rho'|)$ and static floor $2k/3$
(Theorems~\ref{la:thm:score}, \ref{la:thm:env}). &
\FrontCell A; benchmark and threshold profiles N &
\FrontCell The value of $\mathfrak F$ beyond
$F_c(2k/\pi)\le\mathfrak F\le\sigma_z\sqrt\Sigma$; the equilibrium of
the barrier policy with its own Bayesian price; the measure-valued
control equation is formal; attainment of the time-sharing constant
$\tfrac92k$ at $a=0$ requires filter stability after a dump (proved as a
lower bound for deterministic shapes in Section~\ref{gf:sec}, where
public Gaussian bursts also settle the $a>0$ floor at zero; see
Table~\ref{front:tab:ledgerI}). \tabularnewline
\addlinespace
\FrontCell Solved joint equilibrium (Section~\ref{mod:jbs}) &
\FrontCell Batch economy of Section~\ref{mod:fl} with a common report,
rented capacity, a deadline and free entry; symmetric stationary linear
profiles. These are the roots of one scalar gap equation; an active
one exists if and only if $V_0-s>2k$; each strategy is optimal against
all admissible orders and capacities (Proposition~\ref{jbs:prop:eq});
the equilibrium lies on the budget surface with four slack terms zero
(Proposition~\ref{jbs:prop:surface}). Benchmark: $N^*=4$,
$V^*=1.0571$, residuals below $10^{-50}$
(Numerical result~\ref{jbs:num:benchmark}). On 27 grid points, 25 with
entry, $V^*$ is $1.017$, $1.477$ and $2.588$ times the joint floor at
the binding charge (minimum, median, maximum;
Numerical result~\ref{jbs:num:grid}). The lot of Law~III is the
transient of the same recursion (Proposition~\ref{jbs:prop:path}, in its corrected form: a solution of the transition system
is an equilibrium if and only if the round-trip form $\mathcal Q$ is
nonpositive; see Table~\ref{front:tab:ledgerJ}). &
\FrontCell A; equilibrium values and grid N &
\FrontCell Uniqueness of the gap root is proved in
Section~\ref{jmc:sec} (Table~\ref{front:tab:ledgerI}); uniqueness of the
club's report choice and entry count, asymmetric, nonstationary or
nonlinear equilibria remain open (existence for the transition system
at a given report quality is Theorem~\ref{ji:thm:exist}); floors are located on a 600-point scan. The four laws are not four
faces of one closed-form floor: research is degenerate in the lot
corner. \tabularnewline
\end{longtable}
\endgroup

\begingroup\footnotesize\setlength{\LTcapwidth}{\linewidth}
\begin{longtable}{@{}p{0.13\linewidth}p{0.42\linewidth}p{0.10\linewidth}p{0.24\linewidth}@{}}
\caption{Claims ledger, sections added in Edition v37.0 (plus the
certified enclosures added to Section~\ref{hf:sec} in
Table~\ref{front:tab:ledgerH}). N marks numbers obtained by
floating-point or multiprecision computation without an interval
certificate. Each section had an independent automated second read,
whose mathematical and expository corrections are incorporated. Targeted
literature search only. No independent human
review.}\label{front:tab:ledgerI}\\
\toprule
Result & Statement and scope conditions & Evidence & Not claimed; open \\
\midrule
\endfirsthead
\toprule
Result & Statement and scope conditions & Evidence & Not claimed; open \\
\midrule
\endhead
\bottomrule
\endfoot
\FrontCell Dynamic Law~I and discrete normalisation
(Section~\ref{ld:sec}) &
\FrontCell Kim--Omberg Ornstein--Uhlenbeck market-price-of-risk economy,
power utility ($\gamma>0,\gamma\ne1$) of terminal wealth, Assumption~\ref{ld:ass:wp}.
Exact datewise access value $g(t;u)=(2\gamma)^{-1}(1+\rho\sigma C)^2u/(1-uC)$,
additive over finite-interval schedules (Theorem~\ref{ld:thm:add},
Corollary~\ref{ld:cor:date}), equal to $(\gamma/2)\widetilde{\operatorname{Var}}(\pi^I)$
(Proposition~\ref{ld:prop:var}). Excess ratio $1+h=(1+\rho\sigma C)^2/(1-uC)$
has $\operatorname{sign}h=\operatorname{sign}(1-\gamma)\operatorname{sign}(u+2\rho\sigma+\rho^2\sigma^2C)$
and is first order in remaining horizon (Theorem~\ref{ld:thm:sign}):
for $\gamma>1$, Law~I holds strictly at all horizons if $\rho\ge0$, and
fails at all horizons if $\rho<0$ and $4\kappa|\rho|>\sigma(1-\rho^2)$
at stationary variance ($1+h=2.23$ at $\gamma=5,\rho=-0.9,\theta\to\infty$).
Elementary bundle fee $1-e^{-\Gamma(T)}$ (Proposition~\ref{ld:prop:bundle});
$O(\ell^2)$ subscriber lapse loss (Proposition~\ref{ld:prop:lapse}).
Discrete reports on a finite state space: public form of Theorem~M
requires the public covariance, $|\delta_S|^2_{N_0}=\chi^2(P_S\Vert q)$
(Proposition~\ref{ld:prop:norm}, Corollary~\ref{ld:cor:normM}); sharp
logarithmic-utility constant $K(q)\in[L(q_{\min}),1)$ with
$L(x)=-(1-x)\log(1-x)/x\ge\log2$, and $K(q)=L(q_{\min})$ for two states
(Theorem~\ref{ld:thm:log}). &
\FrontCell A; table and $n\ge3$ search N &
\FrontCell Full- and partial-information HJB/duality solutions follow
\citet{kimomberg1996}, \citet{brendle2006} and \citet{colanerietal2021}.
Verification of HJB optimality on multi-segment schedules, assumed in
Assumption~\ref{ld:ass:wp}, and $K(q)=L(q_{\min})$ for $n\ge3$ states,
numerical in Numerical result~\ref{ld:num:K}, are now theorems
(Table~\ref{front:tab:ledgerJ}). Terminal wealth only (no intermediate
consumption), scalar forecast, price-taking buyer. No
single normalisation admits a finite constant for both exponential and
logarithmic discrete buyers. \tabularnewline
\addlinespace
\FrontCell Joint budget uniqueness and non-club research
(Section~\ref{jmc:sec}) &
\FrontCell Seasoned batch economy of Section~\ref{mod:jbs}, $a>0$,
$\nu\ge0$, $k>0$, $N\ge1$, $V_0-s>2k$. Strict monotonicity
$\partial D_N/\partial g\ge(1-1/(2N))\iota(s)/\gamma^2>0$ on
$(g_\circ,V_0-s)$ proves a unique trading-stage equilibrium $g_N(s)$,
strictly decreasing in $N,\nu$ and increasing in $k$
(Theorem~\ref{jmc:thm:mono}, Corollary~\ref{jmc:cor:cs}). Benchmark club
optimum confirmed to 60 digits, $s^*=0.753108905878465567\ldots$, with
interval sign bracket at $s^*\pm10^{-20}$ (Numerical
result~\ref{jmc:num:s}). Nested-source institutions: competing vendors
match the club (Proposition~\ref{jmc:prop:vendor}); open desks buy less
research than the club for $N\ge2$ (Proposition~\ref{jmc:prop:open});
private own desks satisfy $G_+\le\chi|\rho_\Delta'(s)|\le L$
(Theorem~\ref{jmc:thm:G}), with frequent-batch limit $L\to\Xi_G/N$ and
$G_+/L\to(2M_0/r)^2<1$ for $N\ge2$, $=1$ for $N=1$
(Theorem~\ref{jmc:thm:limit}, Corollary~\ref{jmc:cor:short}). At
$\Delta=0.01$ on 25 entry points, own-desk research is $26$ to $97\%$ of
the excess over the floor (median near $50\%$; Numerical
result~\ref{jmc:num:verdict}). &
\FrontCell A; $s^*$ sign bracket C; tables and own-desk existence N &
\FrontCell Nested readings of one common source only; independent
private signals are treated in Section~\ref{ji:sec}
(Table~\ref{front:tab:ledgerJ}). Analytical uniqueness of the club's $s^*$ and
$N^*$, analytical existence of own-desk equilibria, continuous-time desk
game, and asymmetric or mixed desk equilibria are open (no symmetric
own-desk equilibrium with $N\ge2$ found at $\Delta=0.1$ on the scan).
Kink multiplicity follows \citet{hellwigveldkamp2009}. \tabularnewline
\addlinespace
\FrontCell Law~IV Gaussian zero floor and shape rigidity
(Section~\ref{gf:sec}) &
\FrontCell Stationary Gaussian fundamental ($a>0,2k<V_0$), capacity on
demand, exact Bayesian pricing. Concave ray certificate on
$(v,\int|\rho'|)$ (Lemma~\ref{gf:lem:ray}) and cheap descent of cost
$O(\sqrt{v_{\mathrm{lo}}h_0})$ independent of $v_{\mathrm{hi}}$
(Lemma~\ref{gf:lem:descent}). Public periodic four-phase Gaussian linear
bursts achieve $\Pi\ge F$ at $V\le F/\ell_G+CF^2$, and $1/\ell_G$ is
exact across all deterministic-$\beta$ Gaussian linear profiles; no
positive floor $\phi(0+)>0$ holds on any class containing these profiles,
whatever posterior functional is used (Theorem~\ref{gf:thm:zero},
Corollary~\ref{gf:cor:nocert}). For centred deterministic-shape profiles
higher cumulants decay as $e^{-nat}$, so $\limsup_H(\Pi_H-\ell_GV_H)\le0$
for $a>0$, while for $a=0$, $V\ge9kF/(2\sigma_z\sqrt\Sigma)$
(Theorem~\ref{gf:thm:rigid}). &
\FrontCell A; burst table and grid-filter barrier runs N &
\FrontCell Profile statements under exact pricing (no equilibrium). Uses
a public uniformly random phase. The three questions originally left open here are settled or reduced in Section~\ref{cl:sec}
(Table~\ref{front:tab:ledgerJ}): the public phase is not needed, the
constant for random posterior shapes is zero (there is no bound
$V\ge c_{\mathrm{lo}}F$), and a positive floor remains possible only
for memoryless rules. The barrier run ($\Pi/V=1.886$ vs
$\ell_G=1.079$) has no bound on the grid error. \tabularnewline
\addlinespace
\FrontCell Law~IV innovations-only collapse, Lipschitz Fisher bound and
threshold ceiling (Section~\ref{rc:sec}) &
\FrontCell Measurable rules $|\eta(e)|\le\ell_0+\ell_1|e|$, delay
$\tau\ge0$. Innovations representation, variance balance and collapse
bound $\limsup_H V_H\le V_0(1-F^2/c_0^2)$ hold in every closed loop
without filter-density or average-convergence hypotheses
(Theorem~\ref{rc:thm:univ}); closed loops exist uniquely for every
$\tau>0$ (Theorem~\ref{rc:thm:delay}). Under Assumption~\ref{rc:A}
($\eta$ Lipschitz, slope $\ell=\mathrm{Lip}(\eta)/\sigma_z$), $\pi_t$
has an absolutely continuous density with finite entropy, sharp Fisher
bound $\operatorname{E}J_t\le1/\gamma_t$ and floor
$\operatorname{E}V_t\ge\gamma_t$ (Theorem~\ref{rc:thm:fisher}). Band
rules with $V\ge\bar L^2/3$ obey $\Pi\le F_c(k/3)$
(Proposition~\ref{rc:prop:band}). Formal small-$a$ expansion around
score profiles requires $\kappa_2<4/45$ to beat $F_c(k/3)$, whereas
computed $\kappa_2\ge0.1322>4/45$ and diverges at $\tilde M_c=196$
(Proposition~\ref{rc:prop:second}, Numerical result~\ref{rc:num:kappa}). &
\FrontCell A; small-$a$ expansion formal + N; benchmark extrapolation N &
\FrontCell Innovations theorem is \citet{fujisakikallianpurkunita1972}.
Existence of the closed loop without delay is now proved
(Section~\ref{tz:sec}, Table~\ref{front:tab:ledgerJ}). Second
derivatives at kinks, clauses (R4)--(R7) and the pathwise entropy
balance remain open (Remark~\ref{rc:rem:status}). On whether
$F_c(k/3)$ is a ceiling at $a=\tfrac14$: the 3-step extrapolation at
$(M,L)=(20,1.15)$ gives $0.55950\,(0.00007)$ vs $0.55848$ (Numerical
result~\ref{rc:num:bench}), and the half-mesh and fresh-seed runs asked
for there are reported in Numerical result~\ref{tz:num:mesh}. \tabularnewline
\end{longtable}
\endgroup

\begingroup\footnotesize\setlength{\LTcapwidth}{\linewidth}
\begin{longtable}{@{}p{0.13\linewidth}p{0.42\linewidth}p{0.10\linewidth}p{0.24\linewidth}@{}}
\caption{Claims ledger, Edition v38.0: one correction, one open
question decided in the negative, and the four sections added there
(Sections~\ref{lv:sec}, \ref{ji:sec}, \ref{tz:sec} and~\ref{cl:sec},
updated with the post-audit remark fixes, completed mesh table,
targeted literature search and Lean cores of Edition v39.0; see
Table~\ref{front:tab:ledgerK}). N marks numbers obtained by
floating-point computation without an interval certificate. No
independent human review.}\label{front:tab:ledgerJ}\\
\toprule
Result & Statement and scope conditions & Evidence & Not claimed; open \\
\midrule
\endfirsthead
\toprule
Result & Statement and scope conditions & Evidence & Not claimed; open \\
\midrule
\endhead
\bottomrule
\endfoot
\FrontCell Correction: the transition proposition
(Proposition~\ref{jbs:prop:path}) &
\FrontCell Earlier editions stated that every bounded
solution of the transition system \eqref{jbs:eq:path} with the capacity
condition is an equilibrium, and that concavity of the insider's problem
did not use stationarity. Both statements are false when the price
coefficients $\lambda_t$ vary: a round trip that buys at a low
coefficient and sells at a high one can have unbounded payoff. Correct
statement: such a solution is an equilibrium against all orders and
capacities if and only if the round-trip form $\mathcal Q$ of
\eqref{jbs:eq:Q} is nonpositive; the certificate
$c_1\lambda_t/\lambda_{t+1}\le2-\theta_t^2$ for all $t$ is sufficient
(strictness uses $\theta_t\ne0$, automatic on Bayes consistent paths),
$c_1\theta_{t+1}^2\lambda_t\le4\lambda_{t+1}$ is necessary, and
stationary coefficients satisfy the certificate. A synthetic path
violating the condition is given after the proposition. &
\FrontCell A; part~(d) core L;
certificate on the published paths N &
\FrontCell The numerical paths published earlier are not withdrawn: the
certificate holds on all lot-corner paths (including $\Delta=0.005$, now
proved for all lot-corner solutions in Theorem~\ref{igr:thm:lot};
Table~\ref{front:tab:ledgerK}), the nine paths of
Table~\ref{jbs:tab:lot} and the full-cost path (Numerical
results~\ref{jbs:num:lot}, \ref{jbs:num:full}, \ref{igr:num:rt}). No
statement of another section depended on the false clause. \tabularnewline
\addlinespace
\FrontCell Negative answer to question (O2) of Section~\ref{gf:sec:open}
(Section~\ref{cl:sec}) &
\FrontCell Earlier editions asked whether $V\ge c_{\mathrm{lo}}F$
for all adapted profiles with exact Bayesian pricing and capacity on
demand ($a>0$). It does not hold: a privately randomised mirror-decoy
profile has $\Pi\ge F$ and $V\le CF/\sqrt{\ln(1/F)}$ for small $F$
(Theorem~\ref{cl:thm:decoy}, Corollary~\ref{cl:cor:o2}; sharpened to
$CF/\ln(1/F)$ for $a\ge0$ in Section~\ref{df:sec},
Table~\ref{front:tab:ledgerK}), so
$\liminf_{F\downarrow0}F^{-1}\inf\{V:\Pi\ge F\}=0$ and the constant of
question (O1) is zero. Without private randomisation the rate
$V\le F/\ell_G+CF^2$ is attained by a rule whose phase is read from the
order flow, from every initial variance
(Theorem~\ref{cl:thm:clockless}), and $1/\ell_G$ is exact for linear
profiles with gains adapted to the order flow
(Theorem~\ref{cl:thm:ray}). &
\FrontCell A; burst-cycle checks N &
\FrontCell Prescribed profiles under exact pricing, not equilibria of
the capacity game (proved not to be equilibria in
Corollary~\ref{df:cor:silent}). Remarks~\ref{cl:rem:v0}
and~\ref{cl:rem:clockdecoy} were audited and corrected in Edition v39.0
(flow $f=-\varkappa|\alpha|\le0$ at $V_0$; failure of coin independence
of $(Y,\hat Y)$ under order-flow-triggered switches). Dissimulation and
wrong-way manipulation precedents:
\citet{huddarthugheslevine2001,chakrabortyyilmaz2004jet,chakrabortyyilmaz2004jfm,backbaruch2004,yangzhu2020};
covert-communication analogy: \citet{bashgoeckeltowsley2013}. \tabularnewline
\addlinespace
\FrontCell Law~I verification and the sharp discrete constant
(Section~\ref{lv:sec}) &
\FrontCell Economy of Section~\ref{ld:sec}, horizon $T<\theta^*$. For
every access schedule the candidate
$W^{1-\gamma}e^{f^{\mathcal A}}/(1-\gamma)$ dominates the expected
utility of every strategy, with equality at the candidate policy
(Theorem~\ref{lv:thm:ver}); the last clause of
Assumption~\ref{ld:ass:wp} is thereby a theorem and the additivity and
fee formulas hold without it (Corollary~\ref{lv:cor:add}). For every
finite state space $\mathrm{KL}(P\Vert q)\le L(q_{\min})\chi^2(P\Vert q)$,
so $K(q)=L(q_{\min})$, with the cases of equality
(Theorem~\ref{lv:thm:K}, Corollary~\ref{lv:cor:K}; nontrivial for
$\chi^2<q_{\min}/(1-q_{\min})$). The binary inequality
$\tau(1-e^{-I(d)})\le2\tau d^2$ of Example~\ref{lp:ex:binary}
(Proposition~\ref{lv:prop:bin}). &
\FrontCell A; two-state and binary cores L &
\FrontCell The value before any observation needs $1-u_0C(T)>0$, which
is a restriction only for $\gamma<1$ with access at date $0$. Horizons
at or beyond $\theta^*$, intermediate consumption, several forecasts and
countable state spaces are not covered. Related $f$-divergence and
reverse Pinsker bounds:
\citet{makurzheng2020,sasonverdu2016,binette2019,sason2026}. \tabularnewline
\addlinespace
\FrontCell Joint budget with independent private signals; existence
along the transition (Section~\ref{ji:sec}) &
\FrontCell Continuous time, $N$ insiders with independent signals of
precision $\tau$. Exactly one profile in which each trades on the own
forecast error has Bayesian filtering and pricing, in closed form
(Theorem~\ref{ji:thm:closure}); it is optimal against all orders and
capacities if and only if $k=2\xi^2\Omega$ (Theorem~\ref{ji:thm:br}),
and unobserved research requires $\chi=G$ (Theorem~\ref{ji:thm:G}). It
lies above the joint floor (Proposition~\ref{ji:prop:floor}); on this
own-forecast closure family, as $\tau\to\infty$, $V/s_p\to2$ and the net
payoff has the sign of $-6N^3+22N^2-N+1$, positive for $N\le3$ only
(Theorem~\ref{ji:thm:limit}). Batch transition system: a solution
exists for every capacity parameter, and with the capacity condition if
and only if $\bar\gamma^0>2k$ (Theorem~\ref{ji:thm:exist}); for $k$ near
$\bar\gamma^0/2$ every solution is an equilibrium with positive rent
(Corollary~\ref{ji:cor:all}). &
\FrontCell A; cubic sign core L; shares
and certificate margins N &
\FrontCell The closed-form equilibrium, the $N\le3$ precise-research
cutoff and the nonpositive precise-research share belong to the
one-parameter own-forecast closure family only and do not hold at
generic costs (Section~\ref{igr:sec}, Table~\ref{front:tab:ledgerK}).
Along the transition the report quality is given: a club optimum, free
entry and uniqueness remain open (lot-corner equilibrium for all rents
is now Theorem~\ref{igr:thm:lot}). Related higher-order belief dynamics:
\citet{fosterviswanathan1996,pearlmansargent2005,bernhardtseilertaub2010,huotakayama2025}. \tabularnewline
\addlinespace
\FrontCell Law~IV loops without delay and the benchmark ceiling
(Section~\ref{tz:sec}) &
\FrontCell Rules $\eta(e)=\sigma_z(\beta e+g(e))$ with $g$ bounded
Lipschitz. The price map has at most one fixed point and the delayed
prices converge to it, with likelihoods converging in $L^1$
(Theorem~\ref{tz:thm:fp}). Closed loops without delay exist, are unique
in law and are the limit of the delayed loops; for bounded rules
($\beta=0$) in the strict sense, otherwise with public price history
(Theorem~\ref{tz:thm:loop}). The Fisher bound
$\operatorname{E}J_t\le1/\gamma_t$ and the floor
$\operatorname{E}V_t\ge\gamma_t$ pass to the limit
(Corollary~\ref{tz:cor:fisher}). For continuous rules of linear growth
limit loops exist by compactness, without uniqueness, and obey the
collapse bound (Proposition~\ref{tz:prop:relaxed}). Benchmark
$a=\tfrac14$, $k=\tfrac1{10}$: eleven runs over three meshes, three
widths, five seeds, halved time step and three further rules give
extrapolated surplus $0.55886$ to $0.56008$, pooling at $(20,1.15)$ to
$0.56006$ (s.e.\ $0.00002$), $+0.00158$ above $F_c(k/3)=0.55848$
(Numerical result~\ref{tz:num:mesh}). &
\FrontCell A; 11-run mesh, domain, seed and step study N &
\FrontCell The construction is weak; whether the order flow is a
functional of the driving noises, and strictness for $\beta\ne0$, are
open (Remark~\ref{tz:rem:open}; compare
\citealp{benes1971,georgioulindquist2013,masunzhou2017}). The excess
over $F_c(k/3)$ is a lattice computation without an interval
certificate; for $M=30$ and $M=40$ its sign rests on the extrapolation.
No analytic mechanism is known, and the formal small-$a$ expansion has
the opposite sign. \tabularnewline
\addlinespace
\FrontCell Three Lean cores in \texttt{FamaV380}
(Section~\ref{lean:sec:v38}) &
\FrontCell Kernel-checked: strict monotonicity and unique root of the
gap equation of Theorem~\ref{jmc:thm:mono}; the algebra of
Theorem~\ref{ld:thm:sign}(i)--(iii),(v); the relaxation inequality of
Theorem~\ref{hf:thm:floor} in dual form, with $\bar V\ge\tfrac13$ for
$z\ge1.045$. 46 \texttt{theorem}/\texttt{lemma} declarations (63 audited
declarations), axioms \texttt{propext}, \texttt{Classical.choice},
\texttt{Quot.sound} only. &
\FrontCell L &
\FrontCell Registered as library \texttt{FamaV380} in the 133-module
\texttt{lakefile}. The derivation of the gap equation, the properties of
the Riccati solution and the probabilistic inputs of the hidden-entry
floor are hypotheses. \tabularnewline
\end{longtable}
\endgroup

\begingroup\footnotesize\setlength{\LTcapwidth}{\linewidth}
\begin{longtable}{@{}p{0.13\linewidth}p{0.42\linewidth}p{0.10\linewidth}p{0.24\linewidth}@{}}
\caption{Claims ledger, Edition v39.0: push decoys and decoy
non-equilibrium (Section~\ref{df:sec}), independent private signals at
generic costs and the round-trip theorem on transition paths
(Section~\ref{igr:sec}), completed 11-run benchmark ceiling study,
post-audit fixes and prior-art sweep, and the three Lean cores of
Section~\ref{lean:sec:v39}. Rows are updated where Edition v40.0 changes
their status (Table~\ref{front:tab:ledgerL}). N marks numbers obtained
by floating-point computation without an interval certificate. Both
theory sections had an independent automated second read that reported
no error in a statement, and its minor corrections are incorporated.
Targeted literature search only; no independent human
review.}\label{front:tab:ledgerK}\\
\toprule
Result & Statement and scope conditions & Evidence & Not claimed; open \\
\midrule
\endfirsthead
\toprule
Result & Statement and scope conditions & Evidence & Not claimed; open \\
\midrule
\endhead
\bottomrule
\endfoot
\FrontCell Push decoys, logarithmic rate for $a\ge0$, and decoy
non-equilibrium (Section~\ref{df:sec}) &
\FrontCell Gaussian Ornstein--Uhlenbeck or Brownian fundamental
($a\ge0$), capacity on demand, exact Bayesian two-component mixture
pricing with exact cycle-end retraction and no disclosure burst
(Lemma~\ref{df:lem:two}). Push decoys attain $\Pi\ge F$ at
$V\le CF/\ln(1/F)$ for small $F$ with explicit constant
$C=18432\,\varkappa^2/(\sigma_z\sqrt\Sigma\ln2)$, settling $a=0$ in the
negative (Theorem~\ref{df:thm:push}, Corollary~\ref{df:cor:log}). For
all privately adapted profiles: diffusion speed limit on error creation
and Gaussian-coupling bound on harvest against a frozen signal
(Propositions~\ref{df:prop:speed}, \ref{df:prop:frozen}); in two-world
profiles $\operatorname{E}^1\int(1-w)\,d\Lambda\le\lambda+2\ln2$ and
deterministic push schedules satisfy the matching lower bound
$\mathcal V_j/\mathcal P_j\ge\varkappa^2\bar r_1/(4\sigma_z\sqrt\Sigma(\lambda+2\ln2))$
as $\bar\gamma\to0$ (Propositions~\ref{df:prop:acct},
\ref{df:prop:family}). Incentives: any silent mispriced state yields
unbounded payoff, ruling out equilibrium for all four burst/decoy
profiles (Proposition~\ref{df:prop:zero}, Corollary~\ref{df:cor:silent});
always faking gains by $>1/q$ (Proposition~\ref{df:prop:fake}); every
equilibrium of the rational-coin game, in which the trader chooses only
the frequency of fake cycles inside one family, has negative profit
$J(q^*;q^*)\le G_0/P<0$ (Theorem~\ref{df:thm:coin}). &
\FrontCell A; 16-filter price check, closed-loop MC and reduced-diffusion
rate checks N &
\FrontCell Sublinear rates are properties of prescribed profiles under
exact Bayesian pricing, not equilibrium outcomes. A lower bound
$V\ge cF/\ln^m(1/F)$ across all privately adapted profiles is not proved
(missing within-block variation $\operatorname{E}\int(g(e_r)-g(e_s))\,dI_r$
isolated in Remark~\ref{df:rem:missing}); Proposition~\ref{df:prop:family}
carries $\bar r_1$ and assumes deterministic push bias. The negative
profit of the coin game is not a property of the capacity game: there
every equilibrium has a positive surplus
(Table~\ref{front:tab:ledgerL}). Whether the on-demand capacity game has
any equilibrium for a Gaussian fundamental is open. \tabularnewline
\addlinespace
\FrontCell Independent private signals at generic costs
(Section~\ref{igr:sec:indep}) &
\FrontCell Continuous-time stationary economy of Section~\ref{ji:sec:indep},
$N\ge2$. Exact best response to a $K$-state symmetric linear profile is
an LQG filter-and-control rule of private dimension $K+1$
(Proposition~\ref{igr:prop:br}). Profile optimality holds iff the single
exact best-response gain $\varepsilon=0$, forcing non-minimality in
dimension $K+1$; under Hurwitz price response with
$\operatorname{Re}H(\nu/2+i\omega)\ge0$, the objective is jointly
concave in $(x,T)$ and profile orders lie within $\sqrt{2T\varepsilon}$
of the best response (Theorem~\ref{igr:thm:eps}). The joint floor
$V\ge\underline V(F)$ holds for every symmetric profile satisfying
$k=\langle x_i^2\rangle/(2T^2)$, with equality in the revenue-cost step
iff $x_i\propto m_i-p$ (Proposition~\ref{igr:prop:floor}). Across all 34
tested economies $\varepsilon_K$ falls geometrically (by $10$ to
$1.2\cdot10^4$ per state) to rounding error; generic-cost equilibrium
candidates show positive research shares at most tested points (up to $+0.07$) and
positive net rents for $N=4,5$, narrowing two closure-family statements
of Section~\ref{ji:sec} (Numerical results~\ref{igr:num:hier},
\ref{igr:num:generic}). &
\FrontCell A; 34-economy hierarchy and 7 generic-cost candidates N &
\FrontCell Geometric convergence $\varepsilon_K\to0$ is observed in 34
economies, not proved analytically; infinite dimensionality of the
generic equilibrium statistic is a parameter-count heuristic
(Remark~\ref{igr:rem:count}), not a theorem; large precision deviations
are checked on a 13-point grid with re-optimised capacity, and one-state
exclusion uses a three-start sign-restricted search; uniqueness is open. \tabularnewline
\addlinespace
\FrontCell Round-trip recursion and lot-corner equilibrium for all rents
(Section~\ref{igr:sec:rt}) &
\FrontCell Batch transition system \eqref{jbs:eq:path}. In post-trade
gap displacements the round-trip form $\mathcal Q$ is tridiagonal, so
$\mathcal Q\le0$ iff the scalar chain recursion
$h_1=1$, $h_{t+1}=1-\kappa_t/h_t$ ($\kappa_t=c_1\theta_{t+1}^2\lambda_t/(4\lambda_{t+1})$)
stays positive (Theorem~\ref{igr:thm:chain}). On any solution of
\eqref{jbs:eq:path}, the gap certificate
$g_{t+1}\ge c_1\theta_{t+1}\phi_tg_t$ reduces to an explicit inequality
$\mathcal L_c(y_t)\ge\alpha^2qc^2$ in the trade share $y_t$ alone, free
of capacity cost, and implies $\mathcal Q<0$ (Lemma~\ref{igr:lem:id},
Theorem~\ref{igr:thm:gap}, Lemma~\ref{igr:lem:L}). In the lot corner
($\Sigma=s=0$, $a\ge0$, $q<1$, $N\ge1$) every solution satisfies the gap
certificate for all $t$, proving equilibrium at every capacity rent $k$,
insider count, batch length and prior variance
(Theorem~\ref{igr:thm:lot}). For a moving fundamental ($a>0,\iota>0$)
the certificate holds whenever $T\le(\sigma/N)\sqrt{y^\circ/(\gamma_{\max}\Delta)}$
(Proposition~\ref{igr:prop:prim}) and holds on all 26 benchmark and 958
random paths tested, whereas \eqref{jbs:eq:cert} fails on 72 random
paths (Numerical result~\ref{igr:num:rt}). &
\FrontCell A; 26 benchmark paths and 958 random economies N &
\FrontCell Status changed in Edition v40.0
(Table~\ref{front:tab:ledgerL}): for a moving fundamental the capacity
cap is removed for $N\ge2$ by a proof of $\kappa_t\le\tfrac14$ on every
solution, and for $N=1$ the gap certificate is false on computed
solutions, so the statement that it held on all paths tested is limited
to the paths of Numerical result~\ref{igr:num:rt}. Still open: $N=1$
with a moving fundamental at large capacity and frequent batches,
uniqueness of transition paths, club report choice and free entry along
the transition. \tabularnewline
\addlinespace
\FrontCell Completed 11-run ceiling table, remark repairs and transfer
sweep (Sections~\ref{tz:sec:mesh}, \ref{cl:sec}, \ref{jbs:sec:embed}) &
\FrontCell Numerical result~\ref{tz:num:mesh} incorporates all 11
completed lattice-filter runs, adding quarter-mesh $0.00625$ on $[-8,8]$
($0.56007\pm0.00004$) and halved time step $h=1.25\times10^{-4}$
($0.56001\pm0.00005$, unextrapolated $\Pi(h)=0.55977$); pooled
$(M,L)=(20,1.15)$ is $0.56006$ (s.e.\ $0.00002$), $+0.00158$ above
$F_c(k/3)=0.55848$. Audited repairs in Remark~\ref{cl:rem:v0}
($f=-\varkappa|\alpha|\le0$), Remark~\ref{cl:rem:clockdecoy} (coin
dependence of order-flow switches), Proposition~\ref{jbs:prop:path}(d)
($\theta_t\ne0$ in strictness) and Remark~\ref{sa:rem:obstruction}(3).
Targeted sweep across chapters found no further unproved transfer of a
stationary argument to time-varying coefficients. &
\FrontCell A; 11-run lattice study N &
\FrontCell Threshold excess over $F_c(k/3)$ remains an uncertified
discrete-time lattice computation without an analytic mechanism for the
sign change between $a\to0$ and $a=\tfrac14$. The transfer sweep was
regex-guided and targeted, not a full line-by-line re-proof of earlier
chapters. \tabularnewline
\addlinespace
\FrontCell Three new Lean~4 cores
(Section~\ref{lean:sec:v39}) &
\FrontCell Kernel-checked in namespace \texttt{FamaV390}:
\texttt{RoundTripCertificateCore} (Proposition~\ref{jbs:prop:path}(d):
exact two-square dissipation identity, series summability,
$\mathcal Q\le0$, strictness $\mathcal Q<0$ for $\theta_t\ne0$, two-date
necessary condition); \texttt{ReversePinskerBinaryCore}
(Theorem~\ref{ld:thm:log}(iii), Lemma~\ref{lv:lem:two},
Proposition~\ref{lv:prop:bin}: two-state $\mathrm{KL}\le L(q_{\min})\chi^2$
with sharpness and symmetric binary report inequality);
\texttt{CubicInsiderCapCore} (Theorem~\ref{ji:thm:limit}: exact rational
combination and cubic numerator sign cutoff at $N\le3$). 53
\texttt{theorem} declarations (1,013 lines), 50 public declarations
audited to \texttt{propext}, \texttt{Classical.choice},
\texttt{Quot.sound} only. Now registered as the fifth library
\texttt{FamaV390} of the 133-module \texttt{lakefile}. &
\FrontCell L &
\FrontCell Each module compiles individually against Mathlib v4.36.0;
the recorded full build covers the first three libraries. Not
formalised: parts~(o) and~(n) of Proposition~\ref{jbs:prop:path}, the
derivation of the $\tau\to\infty$ asymptotic inputs of
Theorem~\ref{ji:thm:limit}, and Section~\ref{df:sec}. The $n\ge3$ case
of Theorem~\ref{lv:thm:K} and the algebra of Section~\ref{igr:sec:rt}
are formalised in Edition v40.0 (Table~\ref{front:tab:ledgerL}). \tabularnewline
\end{longtable}
\endgroup

\begingroup\footnotesize\setlength{\LTcapwidth}{\linewidth}
\begin{longtable}{@{}p{0.13\linewidth}p{0.42\linewidth}p{0.10\linewidth}p{0.24\linewidth}@{}}
\caption{Claims ledger, Edition v40.0: what every equilibrium of the
capacity game obeys (Section~\ref{ef:sec}), round trips with a moving
fundamental (Section~\ref{mru:sec}), the sign change of the threshold
gap (Section~\ref{fb:sec}), and two new Lean cores
(Section~\ref{lean:sec:v40}). N marks numbers obtained by floating-point
computation without an interval certificate. Sections~\ref{ef:sec}
and~\ref{mru:sec} each had one independent automated second read, which
reported no error in a statement and whose corrections of hypotheses
and wording are incorporated; Section~\ref{fb:sec} had none. Targeted
literature search only; no independent human
review.}\label{front:tab:ledgerL}\\
\toprule
Result & Statement and scope conditions & Evidence & Not claimed; open \\
\midrule
\endfirsthead
\toprule
Result & Statement and scope conditions & Evidence & Not claimed; open \\
\midrule
\endhead
\bottomrule
\endfoot
\FrontCell Mimicry and the surplus of every equilibrium
(Section~\ref{ef:sec}) &
\FrontCell Capacity on demand, proportional rent $\varkappa|x|$,
stationary Ornstein--Uhlenbeck fundamental ($a>0$, $2k<V_0$), strategies
defined by laws with private randomisation. A strategy with the public
forecast functional of a profile produces the same law of order flow,
and its payoff against the price rule of the profile is its covariance
with the fundamental minus rent minus a finite constant
(Lemma~\ref{ef:lem:law}, Theorem~\ref{ef:thm:mimic}). Against every
price rule that is square integrable on Brownian paths a centred
strategy earns its own profile surplus, so every equilibrium with such
a price rule has $\Pi\ge\mathfrak F_{\rm cen}\ge F_c(2k/\pi)$
($0.4656$ at the benchmark), and a centred equilibrium attains
$\mathfrak F_{\rm cen}$ (Theorem~\ref{ef:thm:centred}). Without any
integrability, every price rule leaves the payoff
$\Pi_{\min}>0$ ($0.02915$ at the benchmark;
Theorem~\ref{ef:thm:pos}). No stationary equilibrium has a linear price
with constant impact (Corollary~\ref{ef:cor:linear}). &
\FrontCell A; simulation against eight price rules N &
\FrontCell Existence of an equilibrium is not proved, and neither is
attainment or the value of $\mathfrak F_{\rm cen}$. The inconspicuous
trade identity is that of \citet{kyle1985} and \citet{back1992}, and
Lemma~\ref{ef:lem:law} is a classical method. The negative profit of
Theorem~\ref{df:thm:coin} concerns the restricted coin game only.
Corollary~\ref{ef:cor:linear} needs the proportional rent and $a>0$;
linear equilibria exist under quadratic costs with a fixed value. \tabularnewline
\addlinespace
\FrontCell Conditional equilibrium floor and the within-block term
(Section~\ref{ef:sec}) &
\FrontCell Every stationary equilibrium whose price rule is square
integrable on Brownian paths satisfies
$V\ge v_*(F_*)\ge(v_*(F_*)/c_0)\,\Pi$, where $v_*(F)$ is the least
variance of stationary profiles with surplus at least $F$
(Corollary~\ref{ef:cor:reduce}). For stationary profiles with $xe\ge0$:
$V\ge2k(1-V/V_0)/(27s^2r^2)$ with the public ratio
$r=\operatorname{E}[\lambda R]/(\operatorname{E}\lambda\operatorname{E}R)$,
a rate bound in three further ratios, and an $L^{2q}$ form of
Theorem~\ref{ca:thm:impact} (Theorem~\ref{ef:thm:comove}). Mean-square
modulus $\operatorname{E}(e_t-e_s)^2\le6\Sigma(t-s)(1+a(t-s)/4)$ for
every profile; the within-block term of Remark~\ref{df:rem:missing} is
bounded by the root mean square surprise order; and
$V\operatorname{E}R^2\ge c_0^2(1-V/V_0)^2/(27s^2)$
(Propositions~\ref{ef:prop:modulus}, \ref{ef:prop:rent},
Theorem~\ref{ef:thm:energy}). Memoryless rules: exact flux identity and
floors in the conditional impact (Proposition~\ref{ef:prop:flux},
Corollary~\ref{ef:cor:memoryless}). &
\FrontCell A; 87 resolved lattice-filter runs N &
\FrontCell The floor is conditional: $v_*(F_*)>0$ is not proved, and no
equilibrium argument bounds $r$ (Remark~\ref{ef:rem:supply}). The energy
bound is not uniform in the surprise order, so question (Q1) stays
open. For memoryless rules the dispersion of the impact is measured
(coefficient of variation at most $0.26$), not bounded; the least
variance at positive surplus in the scan is $0.0690$ against the
reflection value $0.0662$. Two under-resolved runs are discarded. The
check of Theorem~\ref{ef:thm:comove}(b) is a consistency check. \tabularnewline
\addlinespace
\FrontCell Round trips with a moving fundamental
(Section~\ref{mru:sec}) &
\FrontCell Batch transition system \eqref{jbs:eq:path}, $a\ge0$,
$\iota\ge0$, $q<1$. The gap certificate (G1) at $t$ implies
$\kappa_t\le\tfrac14$ at $t$, and a violation of the scalar bound forces
four explicit inequalities (Lemmas~\ref{mru:lem:forms},
\ref{mru:lem:viol}, Corollary~\ref{mru:cor:weaker}). For $N\ge2$,
$\kappa_t\le\tfrac14$ on every solution for all primitives, hence
$\mathcal Q<0$, every solution with the capacity condition is an
equilibrium against all orders and capacities, and an equilibrium exists
if and only if $\bar\gamma^0>2k$ (Theorem~\ref{mru:thm:N2},
Corollary~\ref{mru:cor:exist}): the capacity cap of
Proposition~\ref{igr:prop:prim} and the threshold of
Corollary~\ref{ji:cor:all} are removed for $N\ge2$. For $N=1$ the bound
is proved when $\alpha^2q^2\le\tfrac12$, when $y_t\le y^\sharp$, and in
two ranges of $y_{t+1}$ (Proposition~\ref{mru:prop:N1},
Corollary~\ref{mru:cor:N1}), and reduced to a three-batch persistence
property (Proposition~\ref{mru:prop:red}). The transition is a planar
injective recursion (Proposition~\ref{mru:prop:planar}). &
\FrontCell A; $657{,}977$ random states, $1320$ economies N &
\FrontCell For $N=1$ with a moving fundamental, (G1) is false: a
computed solution violates it at four batches while remaining an
equilibrium (Numerical result~\ref{mru:num:G1}; floating point, two
solvers, no interval enclosure). The persistence property (P) is
observed on $37{,}470$ states and proved only for
$y_{t+1}\ge b^*(\alpha^2q)$. Uniqueness of the transition solution is
reduced to (U1) and (U2), neither proved. The club's choice of report
quality along the transition is not addressed. \tabularnewline
\addlinespace
\FrontCell Sign change of the threshold gap (Section~\ref{fb:sec}) &
\FrontCell $\Sigma=\sigma_z=1$, $k=\tfrac1{10}$, threshold rules
$M\operatorname{sign}(e)(|e|-L)_+$ under the exact Bayesian price of the
discrete-time lattice model. On fresh paths the extrapolated gap between
the best rule found and $F_c(k/3)$ is $-0.00151$ at $a=0.03$, $-0.00012$
at $a=0.15$, $+0.00019$ at $a=0.17$ and $+0.00155$ at $a=0.25$, with a
zero at $a_*=0.156$ (statistical s.e.\ $0.002$) from steps $h,2h,4h$ and
$0.152$ ($0.003$) from $h/2,h,2h$ (Numerical results~\ref{fb:num:gap},
\ref{fb:num:astar}). &
\FrontCell N &
\FrontCell Numerical only: no interval certificate, no proof of
continuity in $a$ or of uniqueness of the zero. Between $a=0.15$ and
$0.19$ the sign depends on the step extrapolation (unextrapolated zeros
$0.192$ at $h$ and $0.171$ at $h/2$). The pairs $(M,L)$ at
$a=0.13,0.14,0.16,0.17$ are interpolated, not optimised; a better rule
would lower $a_*$. One value of $k$. No analytic mechanism. \tabularnewline
\addlinespace
\FrontCell Two new Lean~4 cores (Section~\ref{lean:sec:v40}) &
\FrontCell Kernel-checked in namespaces \texttt{FamaV400.SimplexPinsker}
and \texttt{FamaV400.JacobiLot}: \texttt{ReversePinskerSimplexCore}
(Theorem~\ref{lv:thm:K} for every finite state space: the bound, its
equality cases and minimality of $L(q_{\min})$);
\texttt{JacobiLotCornerCore} (Theorem~\ref{igr:thm:chain} for finitely
supported orders and under the certificate, Lemma~\ref{igr:lem:id},
Theorem~\ref{igr:thm:gap}, Lemma~\ref{igr:lem:L} and
Theorem~\ref{igr:thm:lot}). 78 \texttt{theorem} declarations (2,652
lines), 77 public declarations audited to \texttt{propext},
\texttt{Classical.choice}, \texttt{Quot.sound} only. Total formal
distribution: 133 modules, all registered in the six-library
\texttt{lakefile.lean} of the repository (these two as
\texttt{FamaV400}) and built in its continuous integration. &
\FrontCell L &
\FrontCell The recorded axiom check compiled each file individually
against Mathlib v4.36.0. Every theorem about paths is conditional on a
\texttt{Path} structure of which no instance is constructed: existence
of a solution, the capacity condition, the step from no profitable
round trip to equilibrium, and the extension of the exact test beyond
finitely supported orders are not formalised. Nothing of
Sections~\ref{mru:sec}, \ref{ef:sec} or~\ref{fb:sec} is formalised. \tabularnewline
\end{longtable}
\endgroup

\paragraph{Reading the ledger.}
Three rules prevent the most likely misreadings. First, a Lean tag on a
row certifies the algebraic or finite-state core named in the evidence
column, under the stochastic hypotheses stated with the theorem; it does
not certify the theorem as a whole. Second, an interval certificate
speaks for its box and calibration only, and an undecided enclosure is
neither a pass nor a failure. Third, the empirical row neither supports
nor refutes any theorem: its own acceptance gate is not met, and it is
reported for completeness.

\paragraph{Sources and reproduction.}
The formal development, the certificates and their checkers, and the
compiled text are available at
\url{https://github.com/sebthedoc/the-price-of-being-right}, with a
companion site at
\url{https://sebthedoc.github.io/the-price-of-being-right/} and an
archived copy under DOI
\href{https://doi.org/10.5281/zenodo.25591132}{\texttt{10.5281/zenodo.25591132}}
(concept DOI
\href{https://doi.org/10.5281/zenodo.25565264}{\texttt{10.5281/zenodo.25565264}}).
The archived release matches Edition v40.1 and the checksums published
in the repository.
Errors, counterexamples and referee reports are invited at the
repository or at
\href{mailto:sebastian.sonntag@tuni.fi}{\texttt{sebastian.sonntag@tuni.fi}}.

\clearpage
\tableofcontents

\mainmatter
\part*{The four laws}\addcontentsline{toc}{part}{The four laws}
\chapter{Law I. The cost of information}\label{sec:law}

A trader can pay for a forecast out of the improvement it makes to a
portfolio. The size of that improvement depends on how much risk the
trader can bear. The purchase decision also specifies the interval over
which the improvement must cover the fee.

\section{The value of a report}

\paragraph{Definition (forecast increments).}
Let \(m\) be a square-integrable vector of excess drifts
in units of identity return covariance. Write \(\mathcal F=\mathcal
F_t^{\mathrm{pub}}\) for public information, including observed prices,
and \(\mathcal G^u\supseteq\mathcal F\) for the information available to
unit \(u\) with its report. All expectations use the true law. Set
\[
 m^0=\mathbb E[m\mid\mathcal F],\qquad
 \delta=m-m^0,\qquad
 \delta^u=\mathbb E[\delta\mid\mathcal G^u],\qquad
 V=\mathbb E[|\delta|^2\mid\mathcal F].
\]
A report is complete for the decision if \(\delta^u=\delta\) on
participation. Let \(b_u\) be the purchase indicator and
\(w_u=b_u\tau_u\), where risk tolerance \(\tau_u>0\) and \(b_u\) are
\(\mathcal G^u\)-measurable. Write \(T^I=\sum_u w_u\). Payments \(p^u\)
and gains \(g^u\) include the indicator. Assume
\(\mathbb E[w_u|\delta|^2]<\infty\), \(\mathbb E|p^u|<\infty\),
\(\mathbb E|g^u|<\infty\), \(\mathbb E|R|<\infty\) and
\(\mathbb E|C|<\infty\) for each unit, and (when the set of units is
infinite) absolute integrability of the sums and integrals below.

\paragraph{Assumption (instrumental value and financing).}
Assume that the monetary gain satisfies
\(g^u\le w_u|\delta^u|^2/2\). Buyers value the report under the true
law and finance production through receipts \(R\) satisfying
\(\sum_u p^u\ge R\ge C\ge0\). The value bound restricts preferences,
trading opportunities and the outside option. In particular a separate
hedging benefit can invalidate it. Section~\ref{lp:sec} derives the
bound from preferences and information structures, states the classes
in which it is a theorem, and gives the exact excess where it fails:
Law~I is a conditional bound, exact in the quadratic class. Outside it the constant \(\tfrac12\) can fail: by a factor of \(2.20\) in an
example with exponential utility, and for logarithmic utility by a
factor of up to \(2\) against public risk and without bound against
informed risk. Section~\ref{ld:sec} extends the analysis to continuous
time for power utility with a persistent Ornstein--Uhlenbeck forecast
(where intertemporal hedging produces a first-order excess over the
horizon, failing the law when \(\gamma>1\) and \(\rho<0\) with
\(4\kappa|\rho|>\sigma(1-\rho^2)\), by up to \(2.23\) at the benchmark)
and establishes that the public covariance is the unique admissible
common normalisation for discrete reports, with prior-dependent sharp
constant \(K(q)\in[\log 2,1)\) for logarithmic utility.

\paragraph{Lemma (quadratic value and projection).}
For a price taker with no hedging demand, objective
\(q(\theta,z)=\theta\cdot z-|\theta|^2/(2\tau_u)\) and feasible
outside portfolio \(\tau_um^0\), the value bound binds at the informed
optimum. For every report,
\[
 \mathbb E[w_u|\delta|^2\mid\mathcal F]
 =\mathbb E[w_u|\delta^u|^2+w_u|\delta-\delta^u|^2\mid\mathcal F].
\]
\paragraph{Proof.}
Completing the square gives
\(q(\theta,z)=\tau_u|z|^2/2-|\theta-\tau_uz|^2/(2\tau_u)\).
Set \(z=m^0+\delta^u\) and evaluate the loss at the outside portfolio.
For the second identity condition the cross term on \(\mathcal G^u\).
Its coefficient \(w_u\delta^u\) is measurable there and the residual
has conditional mean zero.

\section{Participation and public prices}

\paragraph{Theorem M (Law I).}
Assume instrumental value and financing. For a separable purchase at
each date, refusal leaves all future rights intact. Suppose participation
implies \(p^u\le g^u\) in the buyer's information, with both flows
measurable there. Then almost surely at each such date
\begin{equation}\label{eq:lawone-public}
 2C\le\sum_u w_u|\delta^u|^2,\qquad
 2\mathbb E[C\mid\mathcal F]\le
 \mathbb E[T^I|\delta|^2\mid\mathcal F].
\end{equation}
The conditional conclusion also holds for realized fees satisfying
\(\mathbb E[p^u\mid\mathcal G^u]\le g^u\) with measurable gains.
If instead a buyer purchases access over \([0,H]\) with irreversible
exit, assume additive undiscounted values and individual rationality
\(\mathbb E\int_0^H p_t^u\,dt\le\mathbb E\int_0^H g_t^u\,dt\).
Then
\begin{equation}\label{eq:lawone-bundle}
 2\mathbb E\int_0^H C_t\,dt
 \le\mathbb E\int_0^H T_t^I|\delta_t|^2\,dt .
\end{equation}
The same statement holds for a sum over trading dates.

\paragraph{Proof.}
The first inequality sums the payment and value bounds. The conditional slack in \eqref{eq:lawone-public} decomposes as follows.
\[
\begin{aligned}
 &\mathbb E[T^I|\delta|^2-2C\mid\mathcal F]\\
 &=\mathbb E\bigg[\sum_u\big\{
 w_u|\delta-\delta^u|^2+(w_u|\delta^u|^2-2g^u)
 +2(g^u-p^u)\big\}\\
 &\hspace{35mm} +2\Big(\sum_u p^u-R\Big)+2(R-C)
 \,\bigg|\,\mathcal F\bigg].
\end{aligned}
\]
The lemma gives the identity. Each term has nonnegative conditional
expectation by the hypotheses and the tower property. Thus equality
requires and suffices for complete active reports, exact instrumental
value, binding participation in the stated information,
\(\sum_u p^u=R\) and \(R=C\), almost surely. For bundled access take
expectations and integrate the identity before applying participation.

\paragraph{Remark (the cost of exit).}
On successive unit intervals take independent symmetric private signs
with magnitudes \(1,2\), public mean zero, unit tolerance and complete
reports. Quadratic gains are \(1/2,2\), with fee, receipts and cost all
one per unit time. Remaining surplus is \(1-(1-t)/2\) for \(0\le t\le1\)
and \(2-t\) for \(1\le t\le2\). A buyer who loses subsequent access on
exit stays throughout. On the first interval the proposed datewise
comparison would be \(1\ge2\). Over the contract it is \(5\ge4\).

\paragraph{Corollary (public acquisition).}
For public \(T^I\), the right side of \eqref{eq:lawone-public}'s
conditional comparison is \(T^I V\). If \(C\) is also public this gives
\(T^I V\ge2C\). In particular when \(m=p-\mu\) with public price \(p\),
\(\delta=\mathbb E[\mu\mid\mathcal F]-\mu\) regardless of whether the
price map is invertible.
\paragraph{Proof.}
Pull each measurable factor out of its conditional expectation.
For the price identity subtract \(p-\mathbb E[\mu\mid\mathcal F]\)
from \(p-\mu\).

For instance, take \(T^I=1\), trivial public information, equiprobable
increments \(-2,-1,1,2\) and \(C=\delta^2/2\). The conditional bound
binds at \(V=5/2\), while \(2C=4\) on half the states.

\section{Averages and alternative contracts}

\paragraph{Corollary (capacity averages).}
Assume datewise participation and \(T^I>0\) almost surely. For public
\(T^I\), or for complete reports with realized payment bounds, and
\(T^I\le\bar T\) almost surely,
\[
 \mathbb E|\delta|^2\ge 2\mathbb E[C/T^I]\ge 2\mathbb E C/\bar T .
\]
The first comparison needs no upper cap. With common relative risk
aversion \(\gamma\) and \(T^I=W^I/\gamma\) it yields
\(2\gamma\mathbb E[C/W^I]\) under the same value and division hypotheses.
For conjugate exponents \(q,q'\), even with private tolerance,
\[
 2\mathbb E C\le\|T^I\|_{q'}\||\delta|^2\|_q,\qquad
 \mathbb E|m|^2=\mathbb E|m^0|^2+\mathbb E|\delta|^2 .
\]
\paragraph{Proof.}
Divide the conditional comparison by public tolerance or the realized
comparison by tolerance under completeness. Take expectations.
Hölder's inequality applies directly to the undivided product, and
orthogonality to public forecasts gives the last identity.

\paragraph{Proposition (ex ante fees).}
For a fixed contracting pool let \(A_u=1/\tau_u\) and assume
\(2\mathbb E[A_up^u]\le\mathbb E|\delta^u|^2\) for each unit.
This is participation in growth units for the quadratic log-growth
problem. For other preferences it is a separate hypothesis.
With nonnegative fees and finite
\(\bar T_{\mathrm{sum}}=\sum_u\|\tau_u\|_\infty\),
\[
 2\mathbb E C\le\bar T_{\mathrm{sum}}\mathbb E|\delta|^2.
\]
If \(\mathbb E\tau_u<\infty\) and
\(\operatorname{Cov}(\tau_u,A_up^u)\le0\) for each unit and every
unit of the pool contracts, so that \(T^I=\sum_u\tau_u\), the
coefficient can instead be \(\mathbb E T^I\).
\paragraph{Proof.}
For each buyer, bound the expected fee \(\mathbb E[\tau_u A_up^u]\) by
\(\|\tau_u\|_\infty\mathbb E[A_up^u]\) in the first case and by
\(\mathbb E[\tau_u]\mathbb E[A_up^u]\) in the second. Apply participation
and the projection lemma with unit weight, then sum. The first argument
takes each supremum before summation because each constraint is ex ante.

\paragraph{Proposition (sunk purchases and ancillary benefits).}
For an unbundled lot \(n\) bought by a log-utility investor with
initial wealth \(T_0\), fee
\(0\le K_n<T_0\), and additive expected log-growth improvement
\(\mathbb E\int_0^L|\delta_n|^2dt/2\), participation implies
\[
 \mathbb E\int_0^L|\delta_n|^2dt\ge-2\log(1-K_n/T_0)\ge 2K_n/T_0 .
\]
For datewise gains bounded by
\(w_u(|\delta^u|+\eta_u)^2/2+\psi_u\), with nonnegative allowances
and \(\Psi=\sum_u\psi_u\), one has
\[
 \sqrt{\mathbb E[T^I|\delta|^2]}
 \ge\sqrt{2(\mathbb E[C-\Psi])_+}
      -\sqrt{\mathbb E\sum_u w_u\eta_u^2}.
\]
\paragraph{Proof.}
The fee lowers the logarithm of initial wealth by \(-\log(1-K_n/T_0)\).
A bundled fee imposes this comparison only on aggregate improvement.
For the second claim subtract the ancillary payments, sum, and apply
the triangle inequality in \(L^2\) over states and units with weights
\(w_u\). Projection bounds the norm of the reported increments.

\section{Pricing risk and the choice of utility}

\paragraph{Proposition (a single execution price).}
Suppose a strategic trader's realized conditional objective against
outside option zero is \(q(\theta_i,z_i)\) with tolerance
\(\tilde\tau_i\), \(z_i=\mathbb E[m\mid\mathcal G_i]\), and a common
clearing price in the excess payoff \(m\). With measurable tolerances,
no hedging demand and expected gains covering costs,
\[
 2\mathbb E C\le \mathbb E\sum_i\tilde\tau_i|z_i|^2
 \le\mathbb E\big[(\textstyle\sum_i\tilde\tau_i)|m|^2\big].
\]
\paragraph{Proof.}
Complete the square at the realized price, irrespective of how the
order affects it, and condition on each trader's information. The
outside option zero gives an oracle comparison. Subtracting the public
portfolio requires that portfolio to be available on the same terms.
For one-sided fills with volume shares \(a_k\) and prices \(p_k\),
cash expenditure uses \(\bar p=\sum_k a_kp_k\). For any common forecast
\(z\), convexity gives \(|z-\bar p|^2\le\sum_k a_k|z-p_k|^2\).

\paragraph{Corollary (risk and liquidity).}
Let \(\Pi>0\) cover a lot's cost, let \(J=\mathbb E\int_0^L m_t^2dt\),
and suppose, as hypotheses, the risk and liquidity estimates
\(2\Pi\le\bar T_{\mathrm{sum}}J\) and
\(\Pi^2\le\sigma_z^2\Sigma_0\mathbb E[L]J\) both hold, with positive
denominators. Then
\[
 J\ge\frac{2\Pi}{\min\{\bar T_{\mathrm{sum}},
                       2\sigma_z^2\Sigma_0\mathbb E[L]/\Pi\}} .
\]
The risk estimate binds when
\(\Pi\le2\sigma_z^2\Sigma_0\mathbb E[L]/\bar T_{\mathrm{sum}}\).
The conclusion is the larger of the two assumed lower bounds on \(J\).
The corollary does not derive either estimate.

\paragraph{Proposition (Gaussian information purchases).}
In the scalar CARA-normal experiment with tolerance \(T\), let
\(V_U,V_I>0\) be constant public and informed conditional payoff
variances, and let the informed mean conditional on public information
be Gaussian with variance \(V_U-V_I\). For a sure cost \(C\),
\[
 \rho_{\mathrm{info}}=V_U/V_I-1\ge e^{2C/T}-1\ge2C/T .
\]
\paragraph{Proof.}
With conditional excess mean \(z\) and variance \(V\), optimal expected
negative exponential utility at zero wealth is \(-e^{-z^2/(2V)}\).
Integrating the informed expression over the normal mean multiplies
the public expression by \(\sqrt{V_I/V_U}\). A sure fee multiplies it
again by \(e^{C/T}\). Participation requires their product to be at most
one. Exponential convexity gives the second comparison.

This is the information price in \citet[September 2016 working paper, Proposition~1 and equation~(16)]{garleanupedersen2018}.
\citet{grossmanstiglitz1980} attain the exponential equality at
indifference with zero public excess mean. At positive cost the linear
inequality is strict.

\paragraph{Lemma (jump risk).}
For exponential utility with tolerance \(\tau\), independent Brownian
volatility \(\sigma\) and compound Poisson intensity measure \(\Lambda\),
put
\[
 \psi(\phi)=\tfrac12\sigma^2\phi^2+\int(e^{\phi j}-1)\Lambda(dj),
 \qquad \Lambda_\phi(dj)=e^{\phi j}\Lambda(dj).
\]
Assume that \(\Lambda\) is finite, that \(\psi\) is finite and strictly
convex on an open interval, and that this interval contains optima
\(\psi'(\phi_i)=-\mu_i\) for public and informed drifts \(i=0,s\).
With \(D_f(x,y)=f(x)-f(y)-f'(y)(x-y)\), the gain is
\[
 \frac g\tau=D_{\psi^*}(-\mu_s,-\mu_0)=D_\psi(\phi_0,\phi_s)
 =D_{\rm KL}(\Lambda_{\phi_s}\Vert\Lambda_{\phi_0})
 +\tfrac12\sigma^2(\phi_s-\phi_0)^2 .
\]
\paragraph{Proof.}
For a holding of \(-\tau\phi\), the certainty equivalent per unit of tolerance
is \(-\mu_s\phi-\psi(\phi)\). Subtract its value at \(\phi_0\) from
the optimum and use Legendre duality. Expanding the jump integral
gives the finite-measure divergence
\(\int(r\log r-r+1)d\Lambda_{\phi_0}\) with
\(r=e^{(\phi_s-\phi_0)j}\).

\paragraph{Proposition (power utility in incomplete markets).}
On a finite payoff space let \(P_s\ll P_0\) be a posterior and let
\(Z_i=1+\theta_i\cdot X>0\) denote interior optimal gross wealth under
\(P_i\) for relative risk aversion \(\gamma>0,\ \gamma\ne1\).
Set \(\alpha=1/\gamma\), \(dH_i=Z_0^{1-\gamma}dP_i/
\mathbb E_i Z_0^{1-\gamma}\), and
\(\mathcal M=\{Q\ll P_0:\mathbb E_Q X=0\}\) over probabilities.
For Rényi divergence \(D_\alpha(P\Vert Q)=
(\alpha-1)^{-1}\log\sum_x P(x)^\alpha Q(x)^{1-\alpha}\)
with the usual support conventions,
\[
 \frac{1}{1-\gamma}\log
 \frac{\mathbb E_s Z_s^{1-\gamma}}{\mathbb E_s Z_0^{1-\gamma}}
 =\min_{Q\in\mathcal M}D_\alpha(H_s\Vert Z_0Q)
 \le D_\alpha(H_s\Vert H_0).
\]
\paragraph{Proof.}
Write \(Y=Z_s/Z_0\). Every \(B=Z_0Q\) satisfies \(\mathbb E_B Y=1\).
The first-order condition \(\mathbb E_s[X Z_s^{-\gamma}]=0\)
gives a feasible \(B_*\) proportional to \(Y^{-\gamma}H_s\).
On the posterior support the derivative of
\(\sum H_s^\alpha B^{1-\alpha}\) at \(B_*\) is proportional to
\((1-\alpha)Y\) with positive proportionality factor. The tangent
inequality for convex powers when \(\alpha>1\) and concave powers
when \(\alpha<1\), using \(\sum_{H_s>0}YB\le1\), gives the minimum
after division by \(\alpha-1\) in the logarithmic expression.
Since \(\mathbb E_{H_s}Y^{-\gamma}=\mathbb E_{H_s}Y^{1-\gamma}\),
substitution yields the stated gain. The public first-order condition
makes \(H_0\) feasible.

\paragraph{Remark (ex ante power utility).}
With \(Z_0=1\), averaging the conditional power moments gives
\[
 \log\mathrm{CE}_{\rm ante}
 \le\frac{1}{1-\gamma}\log\mathbb E_S
 \exp\{(1-\gamma)D_\alpha(P_S\Vert P_0)\}
 = I_\alpha^{\rm Sib}(X;S).
\]
Here wealth is in units of initial wealth. The equality follows by
inserting Bayes' formula in the finite sum defining Sibson information.
A complete market has a unique martingale probability and attains
the bound. For \(\gamma>1\), monotonicity in the order bounds the
right side by Shannon information. For \(0<\gamma<1\), the exponential
average can give rare large gains substantial weight.

The last two statements are not claimed as new. Convex duality between
power utility in incomplete markets and divergences over martingale
measures is developed by \citet{gollruschendorf2001}, and the value of
initial information for such investors by
\citet{amendingerbechererschweizer2003}. The horse-race versions go back
to \citet{kelly1956} and \citet{erkipcover1998}; Sibson information is
due to \citet{sibson1969} (see also \citet{csiszar1995}), and its
connection with isoelastic betting is in
\citet{bleulerlapidothpfister2020}. \citet{cabralesgossnerserrano2013}
give the related entropy ordering of information for ruin-averse
investors. They are included to show what replaces the quadratic gain when
relative risk aversion differs from one.

% ===== module lp: Law I from primitives (section of Chapter 1) =====
\begingroup
\providecommand{\E}{}\renewcommand{\E}{\mathbb E}
\providecommand{\R}{}\renewcommand{\R}{\mathbb R}
\providecommand{\Var}{}\renewcommand{\Var}{\operatorname{Var}}
\providecommand{\KL}{}\renewcommand{\KL}{D_{\mathrm{KL}}}
\providecommand{\norm}[1]{}\renewcommand{\norm}[1]{\lVert #1\rVert}
\section{Law I from primitives}\label{lp:sec}

Theorem~M takes the value bound \(g^u\le w_u|\delta^u|^2/2\) as a
hypothesis on the monetary gain. This section asks when that hypothesis
is a theorem. A buyer with risk tolerance \(\tau\) faces a forecast
increment \(\Delta\) measured in units of risk, and the question is
whether the fee she would pay for the report is at most
\(\tfrac{\tau}{2}\E|\Delta|^2\). The bound is derived here from
preferences and information structures, class by class, with the cases
of equality and the cases of strict failure. It is an identity for the
quadratic objective with a common risk matrix, and an inequality under
convex portfolio constraints. For exponential utility with conditionally
Gaussian payoffs the fee has an exact variational formula. That formula
gives \(\tfrac{\tau}{2}\log\det(I+\Omega)\) for Gaussian signals,
equality for signals of constant magnitude at zero public premium, and a
strict violation for skewed signals at a nonzero premium: in the
crash-warning example below the fee is \(2.20\) times the bound. For a
smooth concave utility the law holds to first order in the horizon with
an explicit remainder, and the sign of the next term is computed. For
logarithmic utility in a complete market the constant \(\tfrac12\) fails:
against public risk the sharp constant is \(1\), and against informed
risk no constant holds. Information about the buyer's own
exposure breaks the bound without any forecast increment. The exact
excess is \(\E|\gamma|^2/(2\tau)-\E[\delta\cdot\gamma]\), where
\(\gamma\) is the increment of hedging demand, and the sharp replacement
is \(\tfrac{\tau}{2}(\norm{\delta}_2+\norm{\gamma}_2/\tau)^2\).

Law I is therefore a conditional bound. It is exact in the quadratic
class, a first-order statement for smooth utilities at short horizons,
and false in classes that are named below: by a factor of \(2.20\) in the
crash-warning example, by a factor of up to \(2\) for logarithmic utility in
public-risk units, and without bound for logarithmic utility in
informed-risk units and for exposure news.
Theorem~M and everything derived from it should be read with the
hypothesis in force, and Table~\ref{lp:tab:summary} states what replaces
the hypothesis in each class.

\paragraph{Relation to the literature.}
The Gaussian exponential fee \(\tfrac{\tau}{2}\log(V_U/V_I)\) is that of
\citet{grossmanstiglitz1980}; the divergence bounds and the Bayesian
Cram\'er-Rao bound of Section~\ref{lp:sec:bounds} are textbook
material. \citet{cabralesgossnerserrano2013} order information
structures by entropy for ruin-averse investors, and
\citet{cabralescurellogossnerserrano2026} show that the comparative
statics of the value of information in risk aversion reverse between
investment and insurance problems once background risk is present;
Section~\ref{lp:sec:hedge} computes a related effect, the change in the
fee caused by news about the buyer's own exposure, in the quadratic and
exponential classes. \citet{breugem2026} shows that
exponential utility is the only class in which prices reveal fully
without noise, so that the special role of the exponential class in
Section~\ref{lp:sec:cara} is not confined to the value of a report.
\citet{mingyang2020} studies flexible acquisition, where the buyer
chooses which states to learn about; reports that exclude states are
the ones for which the constant \(\tfrac12\) fails in
Theorem~\ref{lp:thm:log}. \citet{ernstmostovyi2025} value partial
information about jumps by indifference pricing, and
\citet{kadanmanela2026} estimate the aggregate value of information
from order flow and prices and find it far below the fees paid for
active management. That comparison concerns the same inequality
between fees and instrumental value, measured in data. The variational formula of Theorem~\ref{lp:thm:cara}, the
equality condition under constraints in Theorem~\ref{lp:thm:quad}, the
sharp factor \(2\) of Theorem~\ref{lp:thm:log}(v) and the exact hedging
excess of Theorem~\ref{lp:thm:hedge} were derived for this section. A
targeted search found no earlier statement of them, but the search was
not exhaustive and no priority is claimed.

\subsection{Setting}\label{lp:sec:setting}

A signal \(S\) is a random element on a probability space
\((\Omega,\mathcal A,P)\). The traded excess payoff is
\(X\in\R^d\). Unless stated otherwise the conditional covariance of \(X\)
given \(S\) is the identity, which is a choice of units when that
covariance is constant and nonsingular. Write
\[
 z_S=\E[X\mid S],\qquad z_0=\E X,\qquad \delta=z_S-z_0,\qquad
 \E\delta=0 .
\]
In these units the forecast increment in units of informed risk is
\(\Delta=\delta\). The public covariance of \(X\) is
\(I+\Omega\) with \(\Omega=\E[\delta\delta^{\top}]\), and
\(\E|\Delta|^2=\operatorname{tr}\Omega\). The increment in units of
public risk is \((I+\Omega)^{-1/2}\delta\), with mean square
\(\operatorname{tr}\Omega(I+\Omega)^{-1}\). In the scalar case this is
the population \(R^2\) of the forecast. The two normalisations agree to
first order in \(\Omega\) and in continuous time. They differ at finite
horizon, and Corollary~\ref{lp:cor:gauss} shows that the choice decides
whether the law is true. Theorem~M is stated for drifts in units of
identity return covariance, which in continuous time is both
normalisations at once. At a finite horizon its hypothesis is to be
read in units of informed risk, as in this section.

\begin{definition}[value of a report]\label{lp:def:value}
For a utility \(u\), initial wealth \(w\), a set \(\Theta\) of admissible
positions and terminal wealth \(W(\theta)\), the value \(V_{\mathrm{info}}\)
of the report is the fee \(\pi\) paid before the signal is observed that
solves
\[
 \E\Big[\sup_{\theta\in\Theta}\E\big[u(W(\theta)-\pi)\mid S\big]\Big]
 =\sup_{\theta\in\Theta}\E\,u(W(\theta)).
\]
For objectives stated directly in money, \(V_{\mathrm{info}}\) is the
difference of the two optimal values.
\end{definition}

Law I for one buyer is the statement
\begin{equation}\label{lp:eq:law}
 V_{\mathrm{info}}\le\frac{\tau}{2}\,\E|\Delta|^2 .
\end{equation}
The sections below state for each class whether \eqref{lp:eq:law} holds,
when it binds, and what replaces it when it fails. Every numbered
statement of this section is also checked numerically (38 checks, by
quadrature, by direct optimization and by simulation with a fixed seed);
the program and its output are distributed with this edition in the
directory \texttt{verification/generators/v360\_law1\_primitives}.

\subsection{The quadratic class}

\begin{theorem}[quadratic objective, convex constraints]\label{lp:thm:quad}
Let \(q(\theta,z)=\theta\cdot z-|\theta|^2/(2\tau)\), let
\(\Theta\subseteq\R^d\) be nonempty, closed and convex, and let
\(\E|\delta|^2<\infty\). Put \(v(z)=\max_{\theta\in\Theta}q(\theta,z)\)
and \(\theta^*(z)=\arg\max_{\theta\in\Theta}q(\theta,z)\), and let
\(V_{\mathrm{info}}=\E v(z_S)-v(z_0)\). Then
\[
 \frac{1}{2\tau}\,\E\big|\theta^*(z_S)-\theta^*(z_0)\big|^2
 \le V_{\mathrm{info}}\le\frac{\tau}{2}\,\E|\delta|^2 .
\]
The upper bound holds with equality if and only if
\(\tau z_S-\theta^*(z_S)=\tau z_0-\theta^*(z_0)\) almost surely, that is,
if and only if the shadow price of the constraint does not respond to
the signal. In particular it is an identity when \(\Theta=\R^d\).
\end{theorem}

\begin{proof}
Completing the square gives
\(q(\theta,z)=\tau|z|^2/2-|\theta-\tau z|^2/(2\tau)\), so
\(\theta^*(z)\) is the Euclidean projection of \(\tau z\) on \(\Theta\)
and \(v(z)=\tau|z|^2/2-\operatorname{dist}(\tau z,\Theta)^2/(2\tau)\).
The function \(v\) is convex as a maximum of affine functions, with
gradient \(\theta^*(z)\), which is \(\tau\)-Lipschitz because projections
are nonexpansive. Let
\(D_v(y,x)=v(y)-v(x)-\nabla v(x)\cdot(y-x)\). Since \(\E\delta=0\),
\(V_{\mathrm{info}}=\E D_v(z_S,z_0)\). For a convex function with
\(\tau\)-Lipschitz gradient,
\(|\nabla v(y)-\nabla v(x)|^2/(2\tau)\le D_v(y,x)\le\tau|y-x|^2/2\),
which gives both bounds. For equality put
\(h(z)=\tau|z|^2/2-v(z)=\operatorname{dist}(\tau z,\Theta)^2/(2\tau)\),
a convex differentiable function with
\(\nabla h(z)=\tau z-\theta^*(z)\). Then
\(\tau|y-x|^2/2-D_v(y,x)=D_h(y,x)\ge0\). If \(D_h(y,x)=0\) then \(y\)
minimises the nonnegative convex function \(D_h(\cdot,x)\), whose
gradient at \(y\) is \(\nabla h(y)-\nabla h(x)\), so the gradients agree.
The converse follows from \(D_h(y,x)+D_h(x,y)
=(\nabla h(y)-\nabla h(x))\cdot(y-x)\).
\end{proof}

The identity for \(\Theta=\R^d\) is the lemma on quadratic value and projection of the first section of this chapter. The theorem
adds that short-sale limits, leverage caps and other convex restrictions
can only lower the value, and that the quadratic law binds under
constraints exactly when the signal moves the forecast along directions in
which the constraint multiplier is constant. A linear endowment term
\(-\theta\cdot c/\tau\) with constant \(c\) shifts \(z\) by \(-c/\tau\)
and leaves the statement unchanged.

\begin{proposition}[second-moment information]\label{lp:prop:hetero}
Let \(d=1\) and let the conditional variance \(v_S>0\) depend on the
signal, with \(\E v_S<\infty\) and \(\E[z_S^2/v_S]<\infty\). For the objective \(\theta z_S-\theta^2v_S/(2\tau)\), averaged
over signals for the uninformed buyer, and \(\Delta=\delta/\sqrt{v_S}\),
\[
 V_{\mathrm{info}}=\frac{\tau}{2}\Big\{\E\Delta^2
 +2z_0\,\E\big[\delta/v_S\big]
 +z_0^2\Big(\E\big[1/v_S\big]-\frac{1}{\E v_S}\Big)\Big\}.
\]
The last term is nonnegative, and it is positive when \(z_0\ne0\) and
\(v_S\) is not almost surely constant. Hence \eqref{lp:eq:law} is an identity
when \(z_0=0\) or \(v_S\) is constant, and it fails strictly for every
report with \(\delta=0\), \(z_0\ne0\) and nonconstant \(v_S\).
\end{proposition}

\begin{proof}
The informed value is \(\tau\E[z_S^2/v_S]/2\) and the uninformed value is
\(\tau z_0^2/(2\E v_S)\). Expand \(z_S^2=\delta^2+2z_0\delta+z_0^2\). The
sign of the last term is Jensen's inequality for \(x\mapsto1/x\).
\end{proof}

With \(z_0=1\) and \(v_S\in\{1/2,3/2\}\) equiprobable the value is
\(\tau/6\) at \(\Delta=0\). A report about volatility is worth money to a
buyer who already holds a position and is not a forecast increment.

\begin{proposition}[quadratic utility]\label{lp:prop:qu}
Let \(d=1\), \(u(x)=x-x^2/(2\kappa)\) and \(w<\kappa\), so that
\(\tau=\kappa-w\) is the risk tolerance at \(w\), and let \(X\) have unit
conditional variance. The gain in expected utility divided by \(u'(w)\)
is
\[
 G=\frac{\tau}{2}\Big(\E\frac{z_S^2}{1+z_S^2}
 -\frac{z_0^2}{1+z_0^2+\E\delta^2}\Big)
 =\frac{\tau}{2}\,\E\Big[(1+z_S^2)\Big(\frac{z_S}{1+z_S^2}
 -\frac{z_0}{1+z_0^2+\E\delta^2}\Big)^2\Big],
\]
and
\[
 G\le\frac{\tau}{2}\,\frac{\E\delta^2}{1+z_0^2}
 \le\frac{\tau}{2}\,\E\Delta^2 ,
\]
with strict inequality in the first comparison unless \(\delta=0\)
almost surely. For \(\delta=\varepsilon d\) with bounded \(d\),
\(G=\tfrac{\tau}{2}\varepsilon^2\E d^2\,(1-z_0^2)^2/(1+z_0^2)^3
+O(\varepsilon^3)\).
\end{proposition}

\begin{proof}
Exactly, \(\E[u(w+\theta X)\mid S]=u(w)+u'(w)\{\theta z_S-\theta^2
\E[X^2\mid S]/(2\tau)\}\) and \(\E[X^2\mid S]=1+z_S^2\). The first form of
\(G\) follows by maximising. For the second, each conditional objective
is quadratic in \(\theta\) with curvature \((1+z_S^2)/\tau\) and maximiser
\(\theta_S=\tau z_S/(1+z_S^2)\), and the uninformed maximiser \(\theta_0\)
minimises \(\theta\mapsto\E[(1+z_S^2)(\theta_S-\theta)^2]\). Therefore
\(G\le\E[(1+z_S^2)(\theta_S-\theta)^2]/(2\tau)\) for every \(\theta\).
Take \(\theta=\tau g(z_0)\) with \(g(z)=z/(1+z^2)\). Since
\(g(z)-g(y)=(z-y)(1-zy)/((1+z^2)(1+y^2))\) and
\((1-zy)^2\le(1+z^2)(1+y^2)\) with equality only when \(z=-y\),
\((1+z^2)(g(z)-g(y))^2\le(z-y)^2/(1+y^2)\). Equality almost surely
would force \(z_S\in\{z_0,-z_0\}\) with mean \(z_0\), hence
\(\delta=0\). The expansion is a second-order Taylor computation.
\end{proof}

For genuinely quadratic utility the payoff's own squared mean enters the
risk the buyer perceives, and the law holds with room to spare.

\subsection{Exponential utility with conditionally Gaussian payoffs}\label{lp:sec:cara}

\begin{theorem}[exact fee]\label{lp:thm:cara}
Let \(u(x)=-e^{-x/\tau}\). Conditionally on \(S\) let
\(X\sim N(z_S,I_d)\), and let terminal wealth be
\[
 W(\theta)=(\theta+e_S)\cdot X+n_S+\eta ,
\]
where the exposure \(e_S\in\R^d\) and the income forecast \(n_S\in\R\)
are functions of the signal and \(\eta\) is independent of \((S,X)\) with
\(\E e^{-\eta/\tau}<\infty\). Assume
\(\E\exp(-n_S/\tau-|z_S|^2/2)<\infty\). Put
\[
 a_S=\tau z_S-e_S,\qquad
 \frac{dQ}{dP}=\frac{\exp(-n_S/\tau-|z_S|^2/2)}
 {\E\exp(-n_S/\tau-|z_S|^2/2)} .
\]
\begin{enumerate}
\item The informed position is \(a_S\), with conditional certainty
equivalent \(n_S+\tau|z_S|^2/2-\tau\log\E e^{-\eta/\tau}\).
\item The fee of Definition~\ref{lp:def:value} is
\[
 V_{\mathrm{info}}=\tau\,\min_{\theta\in\R^d}\,
 \log\E_Q\exp\Big(\frac{|\theta-a_S|^2}{2\tau^2}\Big),
\]
and it is infinite when the expectation is infinite for every \(\theta\).
\item With \(\sigma_Q^2=\E_Q|a_S-\E_Qa_S|^2\),
\(V_{\mathrm{info}}\ge\sigma_Q^2/(2\tau)\). If
\(|a_S-\E_Qa_S|\le A\) almost surely and \(M=A^2/(2\tau^2)\), then
\(V_{\mathrm{info}}\le\tau\log\big(1+\tfrac{e^{M}-1}{M}\,
\tfrac{\sigma_Q^2}{2\tau^2}\big)\), where \((e^{M}-1)/M\) is read as \(1\)
at \(M=0\).
\end{enumerate}
\end{theorem}

\begin{proof}
The Gaussian moment generating function and a completed square give
\[
 \E\big[e^{-W(\theta)/\tau}\mid S\big]
 =c_\eta\,\exp\Big(-\frac{n_S}{\tau}-\frac{|z_S|^2}{2}\Big)
 \exp\Big(\frac{|\theta+e_S-\tau z_S|^2}{2\tau^2}\Big),
 \qquad c_\eta=\E e^{-\eta/\tau}.
\]
The informed buyer sets the last factor to one, which is (i). A fee
\(\pi\) multiplies informed expected utility by \(e^{\pi/\tau}\). The
uninformed buyer minimises the expectation of the right side over a
constant \(\theta\). Dividing by the informed value turns the first
exponential into the density of \(Q\), and indifference reads
\(e^{\pi/\tau}=\min_\theta\E_Q\exp(|\theta-a_S|^2/(2\tau^2))\). The
minimum is attained whenever the map is finite somewhere: it is strictly
convex and coercive where finite, and it is lower semicontinuous by
Fatou's lemma. For (iii), Jensen's inequality gives
\(\log\E_Qe^{Y}\ge\E_QY\), and
\(\min_\theta\E_Q|\theta-a_S|^2=\sigma_Q^2\). For the upper bound take
\(\theta=\E_Qa_S\) and use \(e^{y}\le1+y(e^{M}-1)/M\) on \([0,M]\).
\end{proof}

The measure \(Q\) weights signals by informed marginal utility. Part
(ii) says that the fee is the exponential cost, under \(Q\), of being
unable to move the position with the signal. The quadratic law
is the first cumulant of that cost.

\begin{corollary}[zero public premium]\label{lp:cor:z0}
In Theorem~\ref{lp:thm:cara} let \(e_S=0\), \(n_S=0\) and \(z_0=0\). Then
\[
 V_{\mathrm{info}}=-\tau\log\E\exp\big(-|\Delta|^2/2\big)
 \le\frac{\tau}{2}\,\E|\Delta|^2 ,
\]
with equality if and only if \(|\Delta|\) is almost surely constant.
\end{corollary}

\begin{proof}
Here \(a_S=\tau\delta\) and \(dQ/dP\propto e^{-|\delta|^2/2}\), so that
\[
 \E_Q\exp\Big(\frac{|\theta-\tau\delta|^2}{2\tau^2}\Big)
 =\frac{e^{|\theta|^2/(2\tau^2)}\,\E e^{-\theta\cdot\delta/\tau}}
 {\E e^{-|\delta|^2/2}}
 \ge\frac{e^{|\theta|^2/(2\tau^2)}}{\E e^{-|\delta|^2/2}},
\]
by Jensen's inequality and \(\E\delta=0\). No moment condition beyond
\(\E|\delta|<\infty\) is used. Hence \(\theta=0\)
is the minimiser and the minimum is \(1/\E e^{-|\delta|^2/2}\). The
inequality and its equality case are Jensen's inequality for the strictly
convex exponential.
\end{proof}

A symmetric binary forecast \(\delta=\pm d\) therefore attains Law I
exactly, with \(V_{\mathrm{info}}=\tau d^2/2\). Any signal whose
magnitude varies gives strict inequality.

\begin{proposition}[nonzero public premium]\label{lp:prop:tilt}
In Theorem~\ref{lp:thm:cara} let \(e_S=0\), \(n_S=0\) and
\(\E e^{-z_0\cdot\delta}<\infty\), and let
\(dQ_0/dP=e^{-z_0\cdot\delta}/\E e^{-z_0\cdot\delta}\). Then
\[
 V_{\mathrm{info}}\le-\tau\log\E_{Q_0}\exp\big(-|\delta|^2/2\big)
 \le\frac{\tau}{2}\,\E_{Q_0}|\delta|^2 .
\]
Assume in addition that \(\E e^{-t\cdot\delta}<\infty\) for all \(t\) in
a neighbourhood of \(z_0\); for \(d=1\) this additional assumption is
not needed. Then the first inequality is an equality if and only if
\(\E[\delta\,e^{-z_0\cdot\delta}]=0\). If \(|\delta|\le\bar D\) almost
surely then
\(V_{\mathrm{info}}\le\tfrac{\tau}{2}e^{|z_0|\bar D}\,\E|\Delta|^2\).
If \(d=1\) and \(\delta=\varepsilon D\) with \(D\) bounded, then
\[
 V_{\mathrm{info}}=\frac{\tau}{2}\big(\E\delta^2-z_0\,\E\delta^3\big)
 +O(\varepsilon^4).
\]
\end{proposition}

\begin{proof}
Take \(\theta=\tau z_0\) in Theorem~\ref{lp:thm:cara}(ii). Then
\(|\theta-a_S|^2=\tau^2|\delta|^2\), and since
\(-|z_0+\delta|^2/2+|\delta|^2/2=-|z_0|^2/2-z_0\cdot\delta\),
\[
 \E_Q e^{|\delta|^2/2}
 =\frac{\E e^{-z_0\cdot\delta}}{\E[e^{-z_0\cdot\delta}e^{-|\delta|^2/2}]}
 =\frac{1}{\E_{Q_0}e^{-|\delta|^2/2}} .
\]
The second inequality is Jensen's. In the variable \(t=\theta/\tau\)
the function minimised in Theorem~\ref{lp:thm:cara}(ii) is a positive
multiple of \(\phi(t)=e^{|t|^2/2-t\cdot z_0}\,\E e^{-t\cdot\delta}\), which
is convex. Under the additional assumption \(\phi\) is finite and
differentiable in a neighbourhood of \(z_0\), so \(z_0\) is the
minimiser exactly when the gradient vanishes there, and that gradient
is proportional to \(\E[\delta e^{-z_0\cdot\delta}]\). Without the
assumption a boundary point of the set where \(\phi\) is finite could
minimise \(\phi\) with no vanishing gradient, which is why it is
imposed for \(d\ge2\). For \(d=1\) it is not needed. If \(z_0=0\) or
\(\delta=0\) almost surely, then \(\E[\delta e^{-z_0\delta}]=0\) and
\(t=z_0\) minimises \(\phi\): in the first case by Jensen's inequality
as in the proof of Corollary~\ref{lp:cor:z0}, in the second because
\(\phi(t)=e^{t^2/2-tz_0}\). Otherwise
\(z_0\,\E[\delta e^{-z_0\delta}]=\operatorname{Cov}(z_0\delta,e^{-z_0\delta})<0\),
so \(\E[\delta e^{-z_0\delta}]\ne0\); the set where \(\phi\) is finite
is an interval that contains \(0\) and \(z_0\), and the one-sided
derivative of \(\log\phi\) at \(z_0\) in the direction of \(0\) has the
sign of \(z_0\,\E[\delta e^{-z_0\delta}]\), which is negative, so
\(z_0\) is not the minimiser. For bounded
\(\delta\), \(e^{-z_0\cdot\delta}\le e^{|z_0|\bar D}\) and
\(\E e^{-z_0\cdot\delta}\ge e^{-z_0\cdot\E\delta}=1\). For the expansion,
\(\E_{Q_0}\delta^2=\E\delta^2-z_0\E\delta^3+O(\varepsilon^4)\) and
\(-\log\E_{Q_0}e^{-\delta^2/2}=\E_{Q_0}\delta^2/2+O(\varepsilon^4)\),
which bounds the fee from above. Let
\(\varphi(\theta)=\tau\log\E_Q\exp((\theta-a_S)^2/(2\tau^2))\). Then
\(\varphi(\theta)-\theta^2/(2\tau)\) is a cumulant generating function,
hence convex, so \(\varphi''\ge1/\tau\) and
\(\min\varphi\ge\varphi(\tau z_0)-\tau\varphi'(\tau z_0)^2/2\). Finally
\(\varphi'(\tau z_0)=-\E_Q[\delta e^{\delta^2/2}]/\E_Q[e^{\delta^2/2}]
=-\E_{Q_0}\delta=z_0\E\delta^2+O(\varepsilon^3)=O(\varepsilon^2)\).
\end{proof}

\begin{corollary}[Gaussian signals]\label{lp:cor:gauss}
In Theorem~\ref{lp:thm:cara} let \(e_S=0\), \(n_S=0\) and
\(\delta\sim N(0,\Omega)\), with \(z_0\) arbitrary. Then
\[
 V_{\mathrm{info}}=\frac{\tau}{2}\log\det(I+\Omega)=\tau\,I(X;S),
\]
where \(I(X;S)\) is mutual information, and for \(\Omega\ne0\)
\[
 \frac{\tau}{2}\operatorname{tr}\Omega(I+\Omega)^{-1}
 <V_{\mathrm{info}}<\frac{\tau}{2}\operatorname{tr}\Omega
 =\frac{\tau}{2}\,\E|\Delta|^2 .
\]
Law I holds strictly in units of informed risk and fails strictly, for
every informative Gaussian report, in units of public risk.
\end{corollary}

\begin{proof}
Restrict to the range of \(\Omega\). Under \(Q\) the increment is
Gaussian with covariance \((I+\Omega^{-1})^{-1}=\Omega(I+\Omega)^{-1}\),
because the tilt adds the identity to the precision and its linear part
moves only the mean. So \(a_S/\tau\) is Gaussian under \(Q\) with
covariance \(\Sigma_Q=\Omega(I+\Omega)^{-1}\), the minimiser is its mean,
and \(\E\exp(|Y|^2/2)=\det(I-\Sigma_Q)^{-1/2}=\det(I+\Omega)^{1/2}\) for
\(Y\sim N(0,\Sigma_Q)\). The bounds are
\(\lambda/(1+\lambda)<\log(1+\lambda)<\lambda\) applied to the
eigenvalues. The mutual information of jointly Gaussian \((X,S)\) is
\(\tfrac12\log\det(I+\Omega)\).
\end{proof}

In the scalar case \(V_{\mathrm{info}}=-\tfrac{\tau}{2}\log(1-R^2)\),
which lies between \(\tfrac{\tau}{2}R^2\) and
\(\tfrac{\tau}{2}R^2/(1-R^2)\). This is the information price of
\citet{grossmanstiglitz1980}, already used in the proposition on
Gaussian information purchases above, and it does not depend on
\(z_0\).

\begin{example}[a crash warning]\label{lp:ex:crash}
Let \(d=1\), \(\tau=1\), \(z_0=1\), and let \(\delta=-2\) with
probability \(0.05\) and \(\delta=2/19\) otherwise. Then
\(\tfrac{\tau}{2}\E\Delta^2=0.105263\), while
Theorem~\ref{lp:thm:cara}(ii), confirmed by direct quadrature of expected
utility, gives \(V_{\mathrm{info}}=0.231754\). The ratio is \(2.20\). The
bound of Proposition~\ref{lp:prop:tilt} is \(e^{2}\) times the law. By the
expansion in that proposition, for small signals \eqref{lp:eq:law} fails
whenever \(z_0\,\E\delta^3<0\): a buyer who is long values a report whose
news is negatively skewed by more than its variance.
\end{example}

\subsection{Smooth concave utility at a short horizon}

\begin{theorem}[first-order law with explicit remainder]\label{lp:thm:smooth}
Let \(d=1\) and \(h\in(0,1]\). Let \(X=h\,m_S+\sqrt h\,\xi\), where
\(\xi\) is independent of \(S\), \(\E\xi=0\), \(\E\xi^2=1\),
\(|\xi|\le\bar\xi\), \(\kappa_3=\E\xi^3\), and \(|m_S|\le\bar m\). Write
\(m_0=\E m_S\) and \(\delta=m_S-m_0\). Positions satisfy
\(|\theta|\le\bar\theta\) with \(\bar\theta>\tau\bar m\). Let \(u\) be
four times continuously differentiable with \(u'>0\) on
\(J=[w-B,w+B]\), \(B=\bar\theta(\bar m+\bar\xi)\), and put
\[
 \tau=-\frac{u'(w)}{u''(w)}>0,\qquad
 c_3=\frac{u'''(w)}{6u'(w)},\qquad
 M_4=\frac{\sup_J|u''''|}{u'(w)} .
\]
Let \(G=\big\{\E\max_\theta\E[u(w+\theta X)\mid S]
-\max_\theta\E u(w+\theta X)\big\}/u'(w)\). Then
\[
 \Big|\,G-\frac{\tau}{2}\,h\,\E\delta^2
 -h^{3/2}\,c_3\kappa_3\tau^3\big(3m_0\E\delta^2+\E\delta^3\big)\Big|
 \le K h^2 ,
\]
\[
 K=2K_1+\frac{\tau L^2}{2},\quad
 K_1=\frac{\bar\theta^2\bar m^2}{2\tau}
 +|c_3|\bar\theta^3(3\bar m+\bar m^3)
 +\frac{M_4\bar\theta^4(\bar m+\bar\xi)^4}{24},\quad
 L=3|c_3\kappa_3|\bar\theta^2 .
\]
Here \(\Var(X\mid S)=h\) and \(\E\Delta^2=h\,\E\delta^2\).
\end{theorem}

\begin{proof}
Taylor's formula at \(w\) gives, for \(|y|\le B\),
\(u(w+y)/u'(w)=u(w)/u'(w)+y-y^2/(2\tau)+c_3y^3+r(y)\) with
\(|r(y)|\le M_4y^4/24\). The conditional moments are
\(\E[X\mid S]=hm_S\), \(\E[X^2\mid S]=h+h^2m_S^2\),
\(\E[X^3\mid S]=h^{3/2}\kappa_3+3h^2m_S+h^3m_S^3\) and
\(\E[X^4\mid S]\le h^2(\bar m+\bar\xi)^4\). Hence the conditional
objective, net of a constant, is
\[
 F_S(\theta)=h\,a_S(\theta)+h^{3/2}b(\theta)+\rho_S(\theta),\qquad
 a_S(\theta)=\theta m_S-\frac{\theta^2}{2\tau},\quad
 b(\theta)=c_3\kappa_3\theta^3 ,
\]
with \(|\rho_S(\theta)|\le K_1h^2\) on \([-\bar\theta,\bar\theta]\). The
uninformed objective is \(\E F_S(\theta)\), of the same form with
\(m_0\) in place of \(m_S\), because \(a_S\) is linear in \(m_S\). Let
\(\theta^*=\tau m\) be the interior maximiser of
\(a(\theta)=\theta m-\theta^2/(2\tau)\). Then
\(a(\theta)=a(\theta^*)-(\theta-\theta^*)^2/(2\tau)\) and
\(|b(\theta)-b(\theta^*)|\le L|\theta-\theta^*|\), so
\[
 0\le\max_{|\theta|\le\bar\theta}\{ha+h^{3/2}b\}
 -\{ha(\theta^*)+h^{3/2}b(\theta^*)\}
 \le\sup_{t\ge0}\Big\{h^{3/2}Lt-\frac{ht^2}{2\tau}\Big\}
 =\frac{\tau L^2h^2}{2}.
\]
Thus each maximum equals \(h\tau m^2/2+h^{3/2}c_3\kappa_3\tau^3m^3\) up
to an error in \([-K_1h^2,(K_1+\tau L^2/2)h^2]\). Subtract the uninformed
value from the mean of the informed values and use
\(\E m_S^2-m_0^2=\E\delta^2\) and
\(\E m_S^3-m_0^3=3m_0\E\delta^2+\E\delta^3\).
\end{proof}

\begin{lemma}[from utility gain to fee]\label{lp:lem:fee}
In the setting of Theorem~\ref{lp:thm:smooth} let \(u\) be concave and three
times continuously differentiable with \(u'>0\) on \(J'=[w-B-\pi,w+B]\), where \(\pi\)
is the fee of Definition~\ref{lp:def:value}, and let
\(M_3=\sup_{J'}|u'''|/u'(w)\). Then \(\pi(1-\eta)\le G\le\pi(1+\eta)\)
with
\[
 \eta=\frac{\bar\theta h\bar m+\pi}{\tau}
 +\frac{M_3}{2}\Big(2\bar\theta^2h(1+h\bar m^2)+2\pi^2\Big).
\]
\end{lemma}

\begin{proof}
Let \(\Phi(p)=\E\max_\theta\E[u(w-p+\theta X)\mid S]\), so that
\(u'(w)G=\Phi(0)-\Phi(\pi)\). The fee is nonnegative: \(G\ge0\) because
the informed buyer can ignore the signal, and \(\Phi\) is decreasing
because \(u'>0\). Evaluating both terms at the maximiser
\(\theta^0_S\) of the first and using concavity,
\(\Phi(0)-\Phi(\pi)\le\pi\,\E u'(w-\pi+\theta^0_SX)\). Evaluating both at
the maximiser \(\theta^\pi_S\) of the second,
\(\Phi(0)-\Phi(\pi)\ge\pi\,\E u'(w+\theta^\pi_SX)\). For
\(Y=\theta_SX-p\) with \(\theta_S\) a function of the signal and
\(p\in\{0,\pi\}\), Taylor's formula gives
\(|\E u'(w+Y)/u'(w)-1|\le|\E Y|/\tau+M_3\E Y^2/2\), with
\(|\E Y|\le\bar\theta h\bar m+\pi\) and
\(\E Y^2\le2\bar\theta^2h(1+h\bar m^2)+2\pi^2\).
\end{proof}

\begin{corollary}[when the law holds for a smooth utility]\label{lp:cor:sign}
In the setting of Theorem~\ref{lp:thm:smooth} and Lemma~\ref{lp:lem:fee},
\(V_{\mathrm{info}}=\tfrac{\tau}{2}\E\Delta^2\,(1+O(\sqrt h))\). Put
\(\beta_3=c_3\kappa_3\tau^3(3m_0\E\delta^2+\E\delta^3)\). If
\(\beta_3<0\) then \eqref{lp:eq:law} holds strictly for all small \(h\). If
\(\beta_3>0\) it fails strictly for all small \(h\), with
\(V_{\mathrm{info}}-\tfrac{\tau}{2}\E\Delta^2=\beta_3h^{3/2}+O(h^2)\).
For quadratic utility \(c_3=0\). For exponential utility
\(c_3\tau^3=\tau/6\), and for relative risk aversion \(\gamma\) at wealth
\(w\), \(\tau=w/\gamma\) and \(c_3\tau^3=(\gamma+1)w/(6\gamma^2)\).
\end{corollary}

\begin{proof}
Since \(u'\) is bounded below by a positive constant on \(J'\), the
proof of Lemma~\ref{lp:lem:fee} gives \(\pi=O(G)=O(h)\), so \(\eta=O(h)\)
and \(\pi=G+O(h^2)\). Apply
Theorem~\ref{lp:thm:smooth}.
\end{proof}

A prudent buyer (\(u'''>0\)) therefore pays more than the quadratic
bound when payoff skewness and the third moment of her informed position
have the same sign, and less otherwise. In the diffusion limit the
correction vanishes relative to the leading term at rate \(\sqrt h\),
which is why the quadratic law is exact in continuous time.

\subsection{Hedging demand}\label{lp:sec:hedge}

Throughout this section the buyer's wealth is \((\theta+e_S)\cdot X\)
plus terms that do not depend on \(\theta\). The exposure \(e_S\) is an
endowment of the traded risk that the report may reveal. Write
\[
 \gamma=e_S-\E e_S
\]
for the increment of hedging demand. The informed position is
\(a_S=\tau z_S-e_S\).

\begin{theorem}[exact violation in the quadratic class]\label{lp:thm:hedge}
Let the conditional objective be
\(q_S(\theta)=(\theta+e_S)\cdot z_S-|\theta+e_S|^2/(2\tau)\), let
\(\E|\delta|^2+\E|\gamma|^2<\infty\), and let
\(V_{\mathrm{info}}=\E\max_\theta q_S(\theta)-\max_\theta\E q_S(\theta)\).
Then
\begin{equation}\label{lp:eq:hedge-exact}
 V_{\mathrm{info}}=\frac{1}{2\tau}\E|a_S-\E a_S|^2
 =\frac{\tau}{2}\,\E\Big|\delta-\frac{\gamma}{\tau}\Big|^2
 =\frac{\tau}{2}\E|\delta|^2
 +\underbrace{\frac{\E|\gamma|^2}{2\tau}-\E[\delta\cdot\gamma]}_{H}.
\end{equation}
\begin{enumerate}
\item Law I holds if and only if \(\E|\gamma|^2\le2\tau\,\E[\delta\cdot
\gamma]\), with equality in \eqref{lp:eq:law} if and only if this holds with
equality.
\item With \(L^2\) norms,
\[
 -\frac{\tau}{2}\norm{\delta}^2\le H\le
 \norm{\delta}\,\norm{\gamma}+\frac{\norm{\gamma}^2}{2\tau},
 \qquad
 V_{\mathrm{info}}\le\frac{\tau}{2}
 \Big(\norm{\delta}+\frac{\norm{\gamma}}{\tau}\Big)^2 .
\]
The upper bounds are attained if and only if \(\gamma=-\kappa\tau\delta\)
almost surely for some \(\kappa\ge0\), or \(\delta=0\). The lower bound
is attained if and only if \(\gamma=\tau\delta\), in which case the
report is worthless.
\end{enumerate}
\end{theorem}

\begin{proof}
Completing the square,
\(q_S(\theta)=\tau|z_S|^2/2-|\theta-a_S|^2/(2\tau)\). The informed value
is \(\tau\E|z_S|^2/2\), and the uninformed value is that number minus
\(\min_\theta\E|\theta-a_S|^2/(2\tau)\), a variance. Since
\(a_S-\E a_S=\tau\delta-\gamma\), \eqref{lp:eq:hedge-exact} follows, and (i)
is its sign. Part (ii) is the Cauchy-Schwarz inequality
\(-\E[\delta\cdot\gamma]\le\norm{\delta}\norm{\gamma}\) with its equality
case, and \(V_{\mathrm{info}}\ge0\) with equality when
\(\tau\delta=\gamma\).
\end{proof}

The allowance \(w_u(|\delta^u|+\eta_u)^2/2\) for ancillary
benefits in the proposition on sunk purchases above is thus derived, with \(\eta_u=\norm{\gamma}/\tau\) in mean
square: it is the hedging increment measured in units of the buyer's own
risk tolerance. The term \(H\) has either sign. An exposure that rises
with good news is a natural hedge and lowers the value of the report. An
exposure that falls with good news, or moves independently of it, raises
the value above the law.

\begin{example}[a report with no forecast increment]\label{lp:ex:exposure}
Let \(z_S=z_0\) almost surely, so that \(\Delta=0\), and let the signal
reveal \(e_S\). In the quadratic class
\(V_{\mathrm{info}}=\Var(e_S)/(2\tau)\). For exponential utility,
Theorem~\ref{lp:thm:cara}(ii) with \(Q=P\) gives
\[
 V_{\mathrm{info}}=\tau\min_\theta\log\E\exp
 \Big(\frac{(\theta-\tau z_0+e_S)^2}{2\tau^2}\Big).
\]
If \(e_S=\pm s\) with equal probability this is \(s^2/(2\tau)\). If
\(e_S\sim N(e_0,\sigma_e^2)\) with \(\sigma_e<\tau\) it is
\(-\tfrac{\tau}{2}\log(1-\sigma_e^2/\tau^2)\), which exceeds
\(\sigma_e^2/(2\tau)\) and is unbounded as \(\sigma_e\uparrow\tau\). For
\(\sigma_e\ge\tau\) the uninformed buyer has expected utility \(-\infty\)
at every position and no finite fee exhausts the value. The right side
of \eqref{lp:eq:law} is zero in every one of these cases.
\end{example}

\begin{proposition}[Gaussian exposure news under exponential utility]
\label{lp:prop:gauss-hedge}
In Theorem~\ref{lp:thm:cara} let \(d=1\), let \((\delta,\epsilon,n_S)\) be
jointly Gaussian with \(\delta\sim N(0,\omega)\) independent of
\(\epsilon\sim N(0,\sigma_\epsilon^2)\), and let
\(e_S=e_0+\beta\delta+\epsilon\). If
\(\varrho=(1-\beta/\tau)^2\,\omega/(1+\omega)+\sigma_\epsilon^2/\tau^2<1\),
then
\[
 V_{\mathrm{info}}=-\frac{\tau}{2}\log(1-\varrho),
\]
and \(V_{\mathrm{info}}=\infty\) if \(\varrho\ge1\). Consequently:
\begin{enumerate}
\item A constant exposure \(e_0\) and Gaussian news \(n_S\) about
non-traded income, with any correlation with the forecast, leave the fee
at \(\tfrac{\tau}{2}\log(1+\omega)\). Linear Gaussian background risk
does not break Law I.
\item Law I holds if and only if \(-\log(1-\varrho)\le\omega\). It fails
for \(\sigma_\epsilon^2\) large enough and, when \(\omega>0\), for
\(\beta<0\) with \(|\beta|\) large enough.
\item At \(\beta=\tau\) and \(\sigma_\epsilon=0\) the fee is zero.
\end{enumerate}
\end{proposition}

\begin{proof}
The density of \(Q\) is proportional to \(\exp(-n_S/\tau-(z_0+\delta)^2/2)\).
Its linear part shifts the mean of the Gaussian vector and leaves the
covariance unchanged. The quadratic part multiplies the law of \(\delta\)
by \(e^{-\delta^2/2}\), which preserves independence from \(\epsilon\)
and changes the variance of \(\delta\) to \(\omega/(1+\omega)\). So
\(a_S=\tau z_0-e_0+(\tau-\beta)\delta-\epsilon\) is Gaussian under \(Q\)
with variance \(\tau^2\varrho\). The minimiser in
Theorem~\ref{lp:thm:cara}(ii) is the mean, and
\(\E e^{Y^2/2}=(1-\varrho)^{-1/2}\) for \(Y\sim N(0,\varrho)\).
\end{proof}

Hedging demand therefore invalidates the law only through news about the
loading of the buyer's wealth on the traded risk. News about the level
of other income is neutral under exponential utility, and a known
loading is neutral in both classes.

\subsection{Information bounds}\label{lp:sec:bounds}

\begin{proposition}[forecast increments and divergences]\label{lp:prop:div}
Let \(d=1\), let \(P_s\ll P_0\) be the conditional and public laws of a
payoff \(X\in[a,b]\), and let \(\delta_s=\E_sX-\E_0X\). Then
\[
 \delta_s^2\le\Var_0(X)\,\chi^2(P_s\Vert P_0),\qquad
 \delta_s^2\le\frac{(b-a)^2}{2}\,\KL(P_s\Vert P_0),\qquad
 \KL(P_s\Vert P_0)\le\log\big(1+\chi^2(P_s\Vert P_0)\big).
\]
The first is an equality if and only if \(dP_s/dP_0\) is an affine
function of \(X\). Averaging over signals,
\(\E\delta^2\le\tfrac12(b-a)^2\,I(X;S)\), and for every buyer in the
class of Theorem~\ref{lp:thm:quad}, with payoff variance \(\sigma^2\),
\[
 V_{\mathrm{info}}\le\frac{\tau}{2}\,\E\Delta^2
 \le\frac{\tau}{4}\,\frac{(b-a)^2}{\sigma^2}\,I(X;S).
\]
\end{proposition}

\begin{proof}
With \(\ell=dP_s/dP_0\),
\(\delta_s=\E_0[(\ell-1)(X-\E_0X)]\), and the first claim is the
Cauchy-Schwarz inequality with its equality case. For the second, the
variational formula for relative entropy gives
\(\lambda\delta_s\le\KL(P_s\Vert P_0)+\log\E_0e^{\lambda(X-\E_0X)}\) for
every real \(\lambda\), and Hoeffding's lemma \citep{hoeffding1963} bounds the last term by
\(\lambda^2(b-a)^2/8\). Optimise over \(\lambda\). The third is Jensen's
inequality: \(\KL=\E_s\log\ell\le\log\E_s\ell=\log(1+\chi^2)\).
\end{proof}

\begin{theorem}[logarithmic utility in a complete market]\label{lp:thm:log}
Let the state space be finite with public probabilities \(q_i>0\), let
state prices equal \(q_i\), and let the signal have posteriors \(P_S\)
with \(\E P_S=q\). A buyer with \(u=\log\) and wealth \(w\) has
\(\tau=w\). Put \(\ell_i=P_S(i)/q_i\),
\(\Delta_S^2=\chi^2(P_S\Vert q)\) and
\(I=\E\,\KL(P_S\Vert q)\). Then:
\begin{enumerate}
\item \(\Delta_S^2\) is the largest squared Sharpe ratio, under the
public variance, of a zero-cost payoff given the signal.
\item \(V_{\mathrm{info}}=\tau(1-e^{-I})\le\tau I\).
\item \(I\le\E\log(1+\Delta_S^2)\le\log(1+\E\Delta^2)\), hence
\[
 V_{\mathrm{info}}\le\tau\,\frac{\E\Delta^2}{1+\E\Delta^2}
 \le\tau\,\E\Delta^2 .
\]
\item With \(r(t)=t\log t-t+1-(t-1)^2/2\),
\[
 I-\frac12\E\Delta^2=\E\sum_iq_i\,r(\ell_i),\qquad
 r\le0\ \text{on }[1,\infty),\qquad
 0\le r(t)\le\frac{(1-t)^2}{2}\ \text{on }[0,1].
\]
So \(I\le\tfrac12\E\Delta^2\) if and only if \(\E\sum_iq_ir(\ell_i)\le0\),
and the excess is at most \(\tfrac12\E\sum_iq_i(1-\ell_i)_+^2\).
\item The supremum of
\(V_{\mathrm{info}}/(\tfrac{\tau}{2}\E\Delta^2)\) over binary experiments
is \(2\). The constant \(\tfrac12\) in \eqref{lp:eq:law} is false for this
class and the constant \(1\) is sharp.
\end{enumerate}
\end{theorem}

\begin{proof}
(i) For a payoff \(Y\) with \(\E_qY=0\),
\(\E_{P_S}Y=\E_q[(\ell-1)Y]\), and Cauchy-Schwarz gives
\((\E_{P_S}Y)^2\le\chi^2\,\Var_q(Y)\), with equality at \(Y=\ell-1\).
(ii) The informed buyer holds wealth \((w-\pi)\ell_i\) in state \(i\),
with expected logarithm \(\log(w-\pi)+\KL(P_S\Vert q)\). The uninformed
buyer holds cash. Indifference is \(\log(w-\pi)+I=\log w\).
(iii) The first inequality is Proposition~\ref{lp:prop:div}, the second is
Jensen's, and \(1-e^{-x}\) is increasing.
(iv) \(\KL=\sum_iq_i(\ell_i\log\ell_i-\ell_i+1)\) and
\(\chi^2=\sum_iq_i(\ell_i-1)^2\). Further \(r(1)=0\) and
\(r'(t)=\log t-(t-1)\le0\), so \(r\) is decreasing, and
\(t\log t-t+1\le(t-1)^2\) follows from \(\log t\le t-1\).
(v) The ratio is at most \(2\) by (iii). Take two states,
\(q\in(0,1)\) the probability of the first, and a signal that announces
the first state for certain with probability \(\alpha\) and otherwise
gives posterior \((q-\alpha)/(1-\alpha)\). As \(\alpha\to0\),
\(I=-\alpha\log q+O(\alpha^2)\) and
\(\E\Delta^2=\alpha(1-q)/q+O(\alpha^2)\), so the ratio tends to
\(-2q\log q/(1-q)\), which tends to \(2\) as \(q\to1\).
\end{proof}

\begin{example}[symmetric and one-sided binary reports]\label{lp:ex:binary}
For two equally likely states and posteriors \(\tfrac12\pm d\),
\(\tfrac12\E\Delta^2=2d^2\) and
\(I=\sum_{k\ge1}(2d)^{2k}/(2k(2k-1))\ge2d^2\), so the growth rate
exceeds the quadratic bound for every \(d>0\). Nevertheless \(V_{\mathrm{info}}=\tau(1-e^{-I})
\le2\tau d^2\), with equality only at full revelation \(d=\tfrac12\),
where both sides equal \(\tau/2\) (Proposition~\ref{lv:prop:bin}). For the one-sided family in the proof of
Theorem~\ref{lp:thm:log}(v) with \((q,\alpha)=(0.9,10^{-2})\),
\((0.99,10^{-3})\), \((0.999,10^{-4})\), \((0.9999,10^{-5})\) the ratio
\(V_{\mathrm{info}}/(\tfrac{\tau}{2}\E\Delta^2)\) is \(1.8865\),
\(1.9890\), \(1.9989\), \(1.9999\). A report that rules out an unlikely
state is small in mean square and is worth up to twice the quadratic
bound to a buyer who can lever against that state.
\end{example}

\begin{remark}[units in the logarithmic case]\label{lp:rem:logunits}
In Theorem~\ref{lp:thm:log} the increment \(\Delta_S^2=\chi^2(P_S\Vert q)\)
is measured against the public variance, and the factor \(2\) and the
sharp constant \(1\) are statements in those units. Measured against
informed risk the increment is
\(\tilde\Delta_S^2=\chi^2(q\Vert P_S)=\sum_iq_i^2/P_S(i)-1\), the largest
squared Sharpe ratio of a zero-cost payoff under the conditional
variance: minimising \(\E_{P_S}Y^2\) subject to \(\E_{P_S}Y=1\) and
\(\E_qY=0\) gives \(Y=a+b\,q/P_S\) and the value \(1+1/\chi^2(q\Vert P_S)\).
The two normalisations rank reports differently. A report that excludes
a state has \(\tilde\Delta_S^2=\infty\), so the one-sided family of
Example~\ref{lp:ex:binary} satisfies \eqref{lp:eq:law} trivially in
informed units, and so does the symmetric binary report, for which
\(\tfrac12\tilde\Delta^2=2d^2/(1-4d^2)=\tfrac12\sum_{k\ge1}(2d)^{2k}\ge I\)
term by term. A report that confirms a state that was unlikely does the
opposite. With two states, prior probability \(q_1\) of the first, and a
signal that with small probability \(\alpha\) gives the posterior
\(\tfrac12\) and otherwise a posterior close to the prior,
\[
 \frac{V_{\mathrm{info}}}{\tfrac{\tau}{2}\E\tilde\Delta^2}\ \longrightarrow\
 \frac{\KL\bigl((\tfrac12,\tfrac12)\,\Vert\,(q_1,1-q_1)\bigr)}
 {\tfrac12\,\chi^2\bigl((q_1,1-q_1)\,\Vert\,(\tfrac12,\tfrac12)\bigr)}
 =\frac{-\tfrac12\log\bigl(4q_1(1-q_1)\bigr)}{\tfrac12(1-2q_1)^2}
 \qquad(\alpha\to0),
\]
because the second posterior contributes terms of order \(\alpha^2\) to
both sides. The limit is \(3.362\) at \(q_1=10^{-2}\) and tends to
infinity as \(q_1\to0\), while the same reports have a ratio below one
in public units (\(0.133\) at \(q_1=10^{-2}\)). For logarithmic utility
the constant \(\tfrac12\) therefore fails under either normalisation:
by a factor of at most \(2\) against public risk, and without bound
against informed risk. The two coincide to first order for small
signals, where the law holds to that order. The numbers of this remark
are computed by a program distributed with the others of this section.
\end{remark}

\begin{proposition}[Fisher information]\label{lp:prop:fisher}
Let \(X=M+\zeta\) with \(\E[\zeta\mid M,S]=0\), let \(M\) have an
absolutely continuous prior density \(p_0\) with
\(p_0(m)\to0\) as \(|m|\to\infty\), finite location Fisher information
\(J_0\) and variance \(v\), and let the signal have a conditional
density given \(M=m\) that is absolutely continuous in \(m\), with
Fisher information \(J_S(m)\) and \(\bar J=\E J_S(M)<\infty\). Then
\[
 \E\delta^2=v-\E\Var(M\mid S)\le v-\frac{1}{\bar J+J_0}.
\]
For a Gaussian prior \(J_0=1/v\) and
\(\E\delta^2\le v^2\bar J/(1+v\bar J)\le v^2\bar J\), with equality in
the first comparison for the Gaussian location experiment
\(S=M+N(0,\sigma^2)\), where \(\bar J=1/\sigma^2\). For a buyer in the
class of Theorem~\ref{lp:thm:quad} with residual payoff variance
\(\sigma_X^2\),
\(V_{\mathrm{info}}\le\tfrac{\tau}{2}\,v^2\bar J/\sigma_X^2\) under a
Gaussian prior.
\end{proposition}

\begin{proof}
\(\E[X\mid S]=\E[M\mid S]\), and the variance decomposition gives the
identity. The inequality is the Bayesian form of the
Cram\'er-Rao bound, \(\E\Var(M\mid S)\ge1/(\bar J+J_0)\)
\citep{vantrees1968,gilllevit1995}. In the Gaussian experiment the posterior variance
is \((1/v+1/\sigma^2)^{-1}\).
\end{proof}

\subsection{What replaces the instrumental-value hypothesis}

Table~\ref{lp:tab:summary} collects the results. The hypothesis
\(g^u\le w_u|\delta^u|^2/2\) of Theorem~M can be replaced by any row in
which the law holds, and by the stated replacement elsewhere. In every
row but one the forecast increment is in units of informed risk. The
exception is the row on logarithmic utility, where it is measured
against public risk (Remark~\ref{lp:rem:logunits}).

\begin{table}[!htbp]
\centering\small
\begin{tabular}{@{}>{\raggedright\arraybackslash}p{0.27\textwidth}>{\raggedright\arraybackslash}p{0.33\textwidth}>{\raggedright\arraybackslash}p{0.33\textwidth}@{}}
\toprule
Class & Status of \(V_{\mathrm{info}}\le\tfrac{\tau}{2}\E|\Delta|^2\) &
Equality, or replacement\\
\midrule
Quadratic objective, convex constraints (Thm.~\ref{lp:thm:quad}) &
holds & equality iff the constraint multiplier is constant across
signals\\
Signal-dependent variance (Prop.~\ref{lp:prop:hetero}) &
identity iff \(z_0=0\) or constant variance; otherwise can fail at
\(\Delta=0\) & add \(\tau z_0\E[\delta/v_S]
+\tfrac{\tau}{2}z_0^2(\E v_S^{-1}-(\E v_S)^{-1})\)\\
Quadratic utility (Prop.~\ref{lp:prop:qu}) & holds strictly &
factor \((1+z_0^2)^{-1}\)\\
Exponential utility, \(z_0=0\) (Cor.~\ref{lp:cor:z0}) & holds &
equality iff \(|\Delta|\) is constant\\
Exponential utility, Gaussian signal (Cor.~\ref{lp:cor:gauss}) &
holds strictly; fails in public-risk units &
\(\tfrac{\tau}{2}\log\det(I+\Omega)\)\\
Exponential utility, \(z_0\ne0\), skewed signal
(Prop.~\ref{lp:prop:tilt}, Ex.~\ref{lp:ex:crash}) &
fails when \(z_0\E\delta^3<0\) for small signals &
\(\tfrac{\tau}{2}\E_{Q_0}|\delta|^2\), at most
\(\tfrac{\tau}{2}e^{|z_0|\bar D}\E|\Delta|^2\)\\
Smooth utility, horizon \(h\) (Thm.~\ref{lp:thm:smooth}) &
holds to first order; sign of the \(h^{3/2}\) term is the sign of
\(u'''(w)\kappa_3(3m_0\E\delta^2+\E\delta^3)\) & explicit remainder
\(Kh^2\)\\
Logarithmic utility, complete market (Thm.~\ref{lp:thm:log}) &
fails; ratio up to \(2\) against public risk, unbounded against
informed risk & \(\tau\E\Delta^2/(1+\E\Delta^2)\) and sharp
constant \(1\), in public units\\
Exposure news, quadratic (Thm.~\ref{lp:thm:hedge}) &
holds iff \(\E|\gamma|^2\le2\tau\E[\delta\cdot\gamma]\) &
\(\tfrac{\tau}{2}(\norm{\delta}+\norm{\gamma}/\tau)^2\), sharp\\
Exposure news, exponential (Prop.~\ref{lp:prop:gauss-hedge}) &
holds iff \(-\log(1-\varrho)\le\omega\) &
\(-\tfrac{\tau}{2}\log(1-\varrho)\), unbounded\\
\bottomrule
\end{tabular}
\caption{Law I by preference and information class.}
\label{lp:tab:summary}
\end{table}

Three conclusions follow for the statement of Theorem M. First, the
hypothesis is a theorem for price takers with a quadratic objective under
any convex position constraint, and for exponential utility with
Gaussian signals when the increment is measured against informed risk.
Second, away from those classes the constant \(\tfrac12\) is a
small-signal constant. It survives with an explicit second-order
remainder for smooth utility at short horizons. For logarithmic utility
it fails by a factor of at most \(2\) against public risk, for reports
that exclude states, and without bound against informed risk, for
reports that confirm an unlikely state
(Remark~\ref{lp:rem:logunits}).
Third, the hedging exclusion in the hypothesis cannot be dropped, and its
cost is now quantified. A known endowment and Gaussian news about other
income are harmless. News about the buyer's loading on the traded risk
adds exactly \(H=\E|\gamma|^2/(2\tau)-\E[\delta\cdot\gamma]\) in the
quadratic class. Under the participation and financing hypotheses of
Theorem M the aggregate law then reads
\[
 \sqrt{2\,\E C}\le
 \sqrt{\E\textstyle\sum_uw_u|\delta^u|^2}
 +\sqrt{\E\textstyle\sum_uw_u|\gamma^u|^2/\tau_u^2}
\]
by the triangle inequality in \(L^2\) over states and buyers, which is
the ancillary-benefit bound of the proposition on sunk purchases with
\(\psi_u=0\) and \(\eta_u=|\gamma^u|/\tau_u\).
\par\endgroup

% ===== module ld: Law I in continuous time and discrete normalisations (Section 1.6 of Chapter 1) =====
\begingroup
\providecommand{\E}{}\renewcommand{\E}{\mathbb E}
\providecommand{\R}{}\renewcommand{\R}{\mathbb R}
\providecommand{\Var}{}\renewcommand{\Var}{\operatorname{Var}}
\providecommand{\Cov}{}\renewcommand{\Cov}{\operatorname{Cov}}
\providecommand{\KL}{}\renewcommand{\KL}{D_{\mathrm{KL}}}
\providecommand{\tE}{}\renewcommand{\tE}{\widetilde{\E}}
\providecommand{\sgn}{}\renewcommand{\sgn}{\operatorname{sign}}
\section[Law I in continuous time and discrete normalisations]{Law I in continuous time: ongoing access to a persistent forecast, and the normalisation of discrete reports}\label{ld:sec}

Theorem~M assumes that the monetary gain of buyer \(u\) from a report
satisfies \(g^u\le w_u|\delta^u|^2/2\), where \(w_u\) is her risk
tolerance and \(\delta^u\) her forecast increment in units of identity
return covariance. Section~\ref{lp:sec} derives this hypothesis for one
buyer and one decision. Two questions were left open there.

The first is dynamic. Theorem~M is applied as a flow statement in
continuous time. For a buyer whose relative risk aversion differs from
one and a forecast that persists, the forecast enters the value
function, and the informed position contains an intertemporal hedging
demand that responds to the forecast. Theorem~\ref{lp:thm:hedge} on
exposure news shows that any component of the position that moves with
the report changes the value of the report by an exact amount. In
continuous time that component is generated by the forecast itself, in
the very setting of Theorem~M. Section~\ref{ld:sec:dyn} computes the
value exactly for power utility of terminal wealth and an
Ornstein--Uhlenbeck market price of risk.

The second concerns units. In continuous time the return covariance over
an instant is the same under every information set, so ``units of
identity return covariance'' is unambiguous. For a report of positive
size it is not: the covariance of the payoff given the report, given the
forecast target, and given public information are three different
matrices, and the law is true or false depending on the choice.
Section~\ref{ld:sec:norm} determines which choice the proof of Theorem~M
admits and gives the sharp constant for logarithmic utility in that
choice.

\paragraph{Results.}
For the Ornstein--Uhlenbeck economy with power utility:
\begin{enumerate}
\item (Theorem~\ref{ld:thm:add}) For any schedule of access, the
logarithmic certainty equivalent equals that of permanent access minus
the integral of \(g(t;u_t)\) over the dates without access, where
\(g(t;u)=(2\gamma)^{-1}(1+\rho\sigma C(T-t))^2\,u/(1-uC(T-t))\) and
\(u_t\) is the buyer's own posterior variance. The flow \(g\) is
deterministic. It does not depend on the level of the forecast, on its
long-run mean or on wealth.
\item (Proposition~\ref{ld:prop:var})
\(g=\tfrac{\gamma}{2}\widetilde{\Var}(\pi^I)\), the variance of the
informed portfolio weight under the posterior weighted by the informed
value function. This is the continuous-time form of the one-period
identity \(V_{\mathrm{info}}=\E|a_S-\E a_S|^2/(2\tau)\).
\item (Theorem~\ref{ld:thm:sign}) The quadratic benchmark is
\(u/(2\gamma)\), so the excess factor is
\(1+h=(1+\rho\sigma C)^2/(1-uC)\) and the excess is
\(H=\frac{\tau}{2}uh\) with
\(h=C(u+2\rho\sigma+\rho^2\sigma^2C)/(1-uC)\) and
\(\sgn h=\sgn(1-\gamma)\,\sgn(u+2\rho\sigma+\rho^2\sigma^2C)\), whose
sign is determined in closed form across horizons.
\item (Proposition~\ref{ld:prop:bundle}) At the stationary variance the
fee for access over \([0,T]\) is \(1-e^{-\Gamma(T)}\) of wealth with
\(\Gamma\) elementary.
\item (Proposition~\ref{ld:prop:lapse}) A subscriber who remembers the
last forecast loses nothing to first order by skipping an instant. A
lapse of length \(\ell\) costs
\((1+\rho\sigma C)^2\sigma^2(1-\rho^2)\ell^2/(4\gamma)+O(\ell^3)\).
Datewise participation with memory therefore supports no fee flow, and
only the bundled form of Theorem~M applies to subscribers.
\end{enumerate}
For discrete reports:
\begin{enumerate}
\setcounter{enumi}{5}
\item (Proposition~\ref{ld:prop:norm}) The realized inequality of
Theorem~M holds in buyer-specific norms. Its public form needs one norm
common to all buyers and measurable with respect to public information.
With discrete reports on a finite state space the public covariance is
the one norm of this kind that always exists, and in it the squared
increment is \(\chi^2(P_S\Vert q)\).
\item (Theorem~\ref{ld:thm:log}) In that norm the smallest constant
valid for a logarithmic buyer and all reports with prior \(q\) is
\(K(q)=\sup_{P\ne q}\KL(P\Vert q)/\chi^2(P\Vert q)\). It satisfies
\(\log 2\le L(q_{\min})\le K(q)<1\) with
\(L(x)=-(1-x)\log(1-x)/x\), and \(K(q)=L(q_{\min})\) for two states (and for every finite state space by
Theorem~\ref{lv:thm:K}). The
constant \(\tfrac12\) fails for every prior, by a factor of at least
\(2\log2\approx1.386\) and less than \(2\).
\end{enumerate}

\paragraph{Relation to the literature.}
The informed problem is that of \citet{kimomberg1996};
\citet{wachter2002} treats the complete-market case \(\rho=-1\) with
consumption. Portfolio choice with an unobserved drift goes back to
\citet{detemple1986} and \citet{gennotte1986}, and \citet{brennan1998}
and \citet{xia2001} study the hedging demand created by learning.
\citet{brendle2006} solves the power-utility problem with unobserved
Ornstein--Uhlenbeck drifts and quantifies the loss of utility from
incomplete information. \citet{colanerietal2021} solve the model used
here under full and partial information by the martingale method, obtain
the relation between the two solutions that appears below as
Lemma~\ref{ld:lem:link} (their Proposition~4.2 in the preprint version,
in their normalisation of the coefficients), and give closed forms for
the fee for knowing the initial value and for knowing the whole path.
What is added here is the decomposition of that fee into a datewise
flow, its additivity over arbitrary schedules of access, the variance
representation, the comparison with the quadratic benchmark of Law~I and
the sign theorem. A targeted search found no earlier statement of these;
the search was not exhaustive and no priority is claimed. The divergence
inequalities of Section~\ref{ld:sec:norm} are standard; the
prior-dependent constant \(K(q)\) and its evaluation for two states were
derived for this section under the same caveat.

\subsection{The value of ongoing access}\label{ld:sec:dyn}

\subsubsection*{Setting}

Returns are measured in units of identity covariance and in excess of
the riskless rate, which is set to zero. On a filtered probability space
with Brownian motions \(B\) and \(Z\) of correlation \(\rho\in[-1,1]\),
\begin{equation}\label{ld:eq:model}
 dR_t=m_t\,dt+dB_t,\qquad
 dm_t=\kappa(\bar m-m_t)\,dt+\sigma\,dZ_t ,
\end{equation}
with \(\kappa>0\) and \(\sigma>0\). The drift \(m\) is the market price
of risk. Wealth follows \(dW_t=W_t\pi_t\,dR_t\) for a portfolio weight
\(\pi\) that is progressively measurable with respect to the buyer's
information and square integrable in time. The buyer maximises
\(\E\,W_T^{1-\gamma}/(1-\gamma)\) with \(\gamma>0\), \(\gamma\ne1\).
Write
\[
 a=\frac{1-\gamma}{\gamma},\qquad b=\rho\sigma,\qquad
 r=\sigma^2+ab^2,\qquad k=\kappa-ab,\qquad
 \eta^2=\kappa^2-a(\sigma^2+2b\kappa).
\]
Note that \(r=\sigma^2(\gamma(1-\rho^2)+\rho^2)/\gamma>0\) and
\(\eta^2-k^2=-ar\).

\begin{definition}[access and own variance]\label{ld:def:access}
An access schedule is a finite union \(\mathcal A\subseteq[0,T]\) of
closed intervals. On \(\mathcal A\) the buyer observes \(m\) and \(R\).
Off \(\mathcal A\) she observes \(R\) only and remembers everything she
has observed. Her prior at date \(0\) is \(m_0\sim N(\hat m_0,u_0)\).
Her own variance \(u_t\) is the conditional variance of \(m_t\) given
her information. It is zero on \(\mathcal A\). Off \(\mathcal A\) the
conditional law is \(N(\hat m_t,u_t)\) with
\begin{equation}\label{ld:eq:kalman}
 d\hat m_t=\kappa(\bar m-\hat m_t)\,dt+(b+u_t)\,(dR_t-\hat m_t\,dt),
 \qquad
 \dot u_t=\sigma^2-2\kappa u_t-(b+u_t)^2 ,
\end{equation}
started from \(u_0\) at date \(0\) and from \(0\) at each exit from
\(\mathcal A\) \citep[Chapter~10]{liptsershiryaev2001}. The innovation
\(dR_t-\hat m_t\,dt\) is a Brownian motion in her filtration.
\end{definition}

The stationary solution of \eqref{ld:eq:kalman} is
\begin{equation}\label{ld:eq:vstat}
 v=-(\kappa+b)+\sqrt{(\kappa+b)^2+\sigma^2(1-\rho^2)} ,
\end{equation}
and the solution started from zero is
\(u(s)=\sigma^2(1-\rho^2)\sinh(\omega s)/(\omega\cosh(\omega s)
+(\kappa+b)\sinh(\omega s))\) with
\(\omega^2=(\kappa+b)^2+\sigma^2(1-\rho^2)\), understood as its
continuous limit \(u(s)\equiv0\) when \(\omega=0\) (which occurs only at
\(\rho=\pm1\) with \(\kappa+b=0\), where \(1-\rho^2=0\)).

In either regime the buyer faces a Markov problem with a scalar state
\(y\) (\(y=m\) with access, \(y=\hat m\) without) of the form
\(dR=y\,dt+d\beta\),
\(dy=\kappa(\bar m-y)\,dt+b_*\,d\beta+c_*\,d\beta^\perp\) for
independent Brownian motions \(\beta,\beta^\perp\) in her filtration,
with \((b_*,c_*)=(b,\sigma\sqrt{1-\rho^2})\) with access and
\((b_*,c_*)=(b+u_t,0)\) without. Writing the value function as
\(W^{1-\gamma}e^{f(t,y)}/(1-\gamma)\), the Hamilton--Jacobi--Bellman
equation after maximisation over \(\pi\) is
\begin{equation}\label{ld:eq:hjb}
 f_t+\mathcal L_{b_*,c_*}[f]=0,\qquad
 \mathcal L_{b_*,c_*}[f]=\frac a2\,(y+b_*f_y)^2+\kappa(\bar m-y)f_y
 +\frac{b_*^2+c_*^2}{2}\,(f_{yy}+f_y^2),
\end{equation}
and the maximiser is \(\pi=(y+b_*f_y)/\gamma\). Write
\(\mathcal L^I=\mathcal L_{b,\sigma\sqrt{1-\rho^2}}\) and
\(\mathcal L^U_t=\mathcal L_{b+u_t,0}\).

\begin{lemma}[informed solution]\label{ld:lem:ko}
The function \(f^I(t,m)=A(t)+B(t)m+\tfrac12C(T-t)m^2\) solves
\(f_t+\mathcal L^I[f]=0\), \(f(T,\cdot)=0\), where \(C(\theta)\) solves
\begin{equation}\label{ld:eq:riccati}
 C'(\theta)=a\,(1+bC)^2-2\kappa C+\sigma^2C^2
 =a-2kC+rC^2,\qquad C(0)=0,
\end{equation}
and \(A,B\) solve linear equations given \(C\). Where it exists,
\begin{equation}\label{ld:eq:Cclosed}
 C(\theta)=\frac{a\sinh(\eta\theta)}{\eta\cosh(\eta\theta)+k\sinh(\eta\theta)},
\end{equation}
read with \(\eta=i|\eta|\) (that is, with \(\sin\) and \(\cos\)) when
\(\eta^2<0\) and as \(a\theta/(1+k\theta)\) when \(\eta=0\). Moreover:
\begin{enumerate}
\item \(C\) is strictly monotone in \(\theta\) with
\(\sgn C(\theta)=\sgn(1-\gamma)\) for \(\theta>0\).
\item If \(\gamma>1\) then \(\eta>|k|\), the solution exists for all
\(\theta\), \(C(\theta)\downarrow C_\infty=a/(\eta+k)\), and
\(1+bC(\theta)>0\). If also \(\rho\ge0\) then \(1+bC(\theta)\in(0,1]\).
\item If \(\gamma<1\) the solution exists on a maximal interval
\([0,\theta^*)\), \(\theta^*\le\infty\), and \(C\) is increasing there.
\end{enumerate}
\end{lemma}

\begin{proof}
Insert the quadratic form into \eqref{ld:eq:hjb} with \(b_*=b\),
\(b_*^2+c_*^2=\sigma^2\) and collect powers of \(m\). The coefficient of
\(m^2\) gives \eqref{ld:eq:riccati} in \(\theta=T-t\); the coefficients
of \(m\) and \(1\) give
\(\dot B=-a(1+bC)bB-\kappa\bar mC+\kappa B-\sigma^2BC\) and
\(\dot A=-\tfrac a2b^2B^2-\kappa\bar mB-\tfrac12\sigma^2(C+B^2)\) in
calendar time. Formula \eqref{ld:eq:Cclosed} is the solution of a scalar
Riccati equation with constant coefficients and discriminant
\(4\eta^2\), and is verified by differentiation. (i) The equation is
autonomous and \(C'(0)=a\ne0\), so \(C\) is strictly monotone until it
reaches a zero of the right side, which it does not reach in finite
time. (ii) For \(\gamma>1\), \(a\in(-1,0)\) and
\(\eta^2=\kappa^2+|a|(\sigma^2+2b\kappa)\ge|a|(\kappa-\sigma)^2
+(1-|a|)\kappa^2>0\), and \(\eta^2-k^2=|a|r>0\). The denominator of
\eqref{ld:eq:Cclosed} is then positive and \(C\) decreases to
\(a/(\eta+k)\). If \(b\le0\) then \(bC\ge0\). If \(b>0\), suppose \(C\)
reached \(-1/b\) at a first \(\theta_1\). There
\(C'(\theta_1)=2\kappa/b+\sigma^2/b^2>0\) by \eqref{ld:eq:riccati}, which
contradicts \(C\) decreasing. So \(1+bC\in(0,1]\). (iii) is (i) together
with local existence.
\end{proof}

\begin{lemma}[Gaussian averaging and the link]\label{ld:lem:link}
For \(f=A+Bm+\tfrac12Cm^2\) and \(1-uC>0\) put
\(\mathcal G_u[f](y)=\log\E\exp f(y+\sqrt u\,\xi)\), \(\xi\sim N(0,1)\).
Then \(\mathcal G_u[f](y)=A_u+B_uy+\tfrac12C_uy^2\) with
\[
 C_u=\frac{C}{1-uC},\qquad B_u=\frac{B}{1-uC},\qquad
 A_u=A-\frac12\log(1-uC)+\frac{uB^2}{2(1-uC)} ,
\]
and the weighted law with density proportional to \(e^{f(m)}\) against
\(N(y,u)\) is \(N\big((y+uB)/(1-uC),\,u/(1-uC)\big)\). If \(1-uC\le0\)
the expectation is infinite.
\end{lemma}

\begin{proof}
Complete the square in the Gaussian integral.
\end{proof}

\begin{assumption}[well-posedness]\label{ld:ass:wp}
The horizon satisfies \(T<\theta^*\), and \(1-u_tC(T-t)>0\) for every
\(t\) along the schedules considered, including \(u_0\) at \(t=0\). The
exponential-quadratic solutions of the Hamilton--Jacobi--Bellman systems
below are the value functions.
\end{assumption}

For \(\gamma>1\) the first two conditions hold automatically, because
\(C\le0\). The last statement is the verification theorem for this
model: \citet{kimomberg1996} and \citet{hondakamimura2011} under full
information, and \citet{colanerietal2021} under both full and partial
information by duality. On a schedule each segment is a problem of the
same type with deterministic coefficients and an exponential-quadratic
terminal condition. This section keeps verification for such terminal
conditions as a hypothesis; it is proved in Section~\ref{lv:sec}
(Theorem~\ref{lv:thm:ver}), so the last clause of the assumption is a
theorem. The identities below are identities between the solutions of
the equations and do not depend on it. The verification program checks the value of the informed policy by
simulation and the uninformed value by martingale duality.

\subsubsection*{The generating identity}

\begin{proposition}[one operator applied to the averaged informed value]
\label{ld:prop:gen}
Let \(f(t,m)\) be twice continuously differentiable in \(m\) and once in
\(t\) on an interval of dates, with \(f_t+\mathcal L^I[f]=0\), and let
\(u_t>0\) solve the variance equation in \eqref{ld:eq:kalman}. Suppose
\(e^{f(t,\cdot)}\), its first two derivatives in \(m\) and its
derivative in \(t\) are integrable against \(N(y,u_t)\), locally
uniformly in \((t,y)\), with Gaussian boundary terms vanishing. Put
\(\Psi(t,y)=\mathcal G_{u_t}[f(t,\cdot)](y)\) and let \(\tE\) denote
expectation under the law of \(m\) with density proportional to
\(e^{f(t,m)}\) against \(N(y,u_t)\). Then
\begin{equation}\label{ld:eq:gen}
 \Psi_t+\mathcal L^U_t[\Psi]
 =-\frac a2\,\widetilde{\Var}\big(m+b\,f_m(t,m)\big)
 =-(1-\gamma)\,\frac{\gamma}{2}\,\widetilde{\Var}\big(\pi^I(t,m)\big),
\end{equation}
where \(\pi^I=(m+bf_m)/\gamma\) is the informed portfolio weight.
\end{proposition}

\begin{proof}
Write \(\varphi_u\) for the density of \(N(0,u)\), so that
\(e^{\Psi(t,y)}=\int e^{f(t,m)}\varphi_{u_t}(m-y)\,dm\). Differentiating
under the integral after the substitution \(m=y+\varepsilon\),
\[
 \Psi_y=\tE f_m,\qquad \Psi_{yy}+\Psi_y^2=\tE[f_{mm}+f_m^2].
\]
Since \(\partial_u\varphi_u=\tfrac12\varphi_u''\), two integrations by
parts give \(\Psi_t=\tE f_t+\tfrac12\dot u_t\,\tE[f_{mm}+f_m^2]\). One
integration by parts gives, for smooth \(h\) of moderate growth,
\begin{equation}\label{ld:eq:stein}
 \tE[(m-y)\,h(m)]=u_t\,\tE[h'(m)+h(m)f_m(m)] .
\end{equation}
With \(h=1\) this is \(y=\tE m-u_t\tE f_m\), hence
\(y+(b+u_t)\Psi_y=\tE[m+bf_m]\). With \(h=f_m\) it is
\(\tE[(m-y)f_m]=u_t\tE[f_{mm}+f_m^2]\). Now substitute
\(\tE f_t=-\tE\mathcal L^I[f]\):
\begin{align*}
 \Psi_t+\mathcal L^U_t[\Psi]
 &=-\frac a2\tE(m+bf_m)^2+\frac a2\big(\tE[m+bf_m]\big)^2
 +\kappa\,\tE[(m-y)f_m]\\
 &\quad+\frac12\Big(\dot u_t+(b+u_t)^2-\sigma^2\Big)\tE[f_{mm}+f_m^2] .
\end{align*}
The last two terms combine to
\(\tfrac12(\dot u_t+(b+u_t)^2-\sigma^2+2\kappa u_t)\,\tE[f_{mm}+f_m^2]\),
which is zero by \eqref{ld:eq:kalman}.
\end{proof}

The proof uses the linear dynamics of \(m\) and the Gaussian posterior.
It does not use the quadratic form of \(f\). The filtering equation
enters only through the cancellation in the last line: the rate at which
the uninformed buyer's posterior variance changes is exactly what makes
the second-order terms of the two problems agree.

For the quadratic solution of Lemma~\ref{ld:lem:ko},
\(m+bf_m=(1+bC)m+bB\), and by Lemma~\ref{ld:lem:link} the right side of
\eqref{ld:eq:gen} is \(-(1-\gamma)g\) with
\begin{equation}\label{ld:eq:g}
 g(t;u)=\frac{1}{2\gamma}\,\frac{\big(1+\rho\sigma\,C(T-t)\big)^2\,u}
 {1-u\,C(T-t)} .
\end{equation}

\subsubsection*{Additivity over access schedules}

\begin{theorem}[value of any access schedule]\label{ld:thm:add}
Let Assumption~\ref{ld:ass:wp} hold. For a schedule \(\mathcal A\) with
own variance path \(u_t\), put
\(\Lambda(t)=\int_{[t,T]\setminus\mathcal A}g(s;u_s)\,ds\). The value
function of the buyer is \(W^{1-\gamma}e^{f^{\mathcal A}}/(1-\gamma)\)
with
\begin{align*}
 f^{\mathcal A}(t,m)&=f^I(t,m)-(1-\gamma)\Lambda(t)
 &&(t\in\mathcal A),\\
 f^{\mathcal A}(t,\hat m)&=\mathcal G_{u_t}[f^I(t,\cdot)](\hat m)
 -(1-\gamma)\Lambda(t) &&(t\notin\mathcal A).
\end{align*}
Consequently the certainty-equivalent wealth of the schedule at date
\(0\), before any observation, is
\begin{equation}\label{ld:eq:ce}
 \mathrm{CE}^{\mathcal A}=\mathrm{CE}^{[0,T]}\,
 \exp\Big(-\int_{[0,T]\setminus\mathcal A}g(t;u_t)\,dt\Big),
\end{equation}
and a buyer indifferent between schedule \(\mathcal A\) at a fee
\(\phi W_0\) paid at date \(0\) and schedule \(\mathcal A'\) at no fee
has
\[
 -\log(1-\phi)=\int_{[0,T]\setminus\mathcal A'}g(t;u'_t)\,dt
 -\int_{[0,T]\setminus\mathcal A}g(t;u_t)\,dt .
\]
The coefficients of \(m\) and \(m^2\) in the value function are those of
permanent access at every date and for every schedule.
\end{theorem}

\begin{proof}
Backward induction over the finitely many segments. At \(T\) both
expressions vanish, because \(f^I(T,\cdot)=0\) and \(\Lambda(T)=0\). On
a segment inside \(\mathcal A\), \(\Lambda\) is constant, and
\eqref{ld:eq:hjb} involves \(f\) only through its derivatives, so
\(f^I-(1-\gamma)\Lambda\) solves the informed equation with the correct
value at the right end. At the left end \(s\) of such a segment the
buyer arrives with posterior \(N(\hat m_s,u_{s-})\), wealth is
continuous, and the value just before the observation is the conditional
expectation of the value just after, which is \(\mathcal G_{u_{s-}}\)
applied to \(f^I(s,\cdot)-(1-\gamma)\Lambda(s)\). On a segment outside
\(\mathcal A\), let
\(\Phi=\mathcal G_{u_t}[f^I(t,\cdot)]-(1-\gamma)\Lambda(t)\). By
Proposition~\ref{ld:prop:gen} and \(\dot\Lambda=-g\),
\(\Phi_t+\mathcal L^U_t[\Phi]=-(1-\gamma)g+(1-\gamma)g=0\), with the
correct value at the right end. At the left end \(e\) of such a segment,
if \(e>0\), the buyer has just lost access, \(u_e=0\), \(\hat m_e=m_e\)
and \(\mathcal G_0\) is the identity, so the value is continuous. The
certainty equivalent is \(W_0\exp(f/(1-\gamma))\), and at date \(0\)
before any observation the value of every schedule is
\(\mathcal G_{u_0}[f^I(0,\cdot)](\hat m_0)-(1-\gamma)\Lambda(0)\), which
gives \eqref{ld:eq:ce} and the fee.
\end{proof}

\begin{corollary}[datewise value]\label{ld:cor:date}
For a buyer with own variance \(u\) at date \(t\) who will have access
from \(t+dt\) on whatever she does at \(t\), access over \([t,t+dt]\) is
worth the fraction \(g(t;u)\,dt\) of her wealth. In units of her risk
tolerance \(\tau_t=W_t/\gamma\) and of the mean square forecast
increment \(\E|\delta_t|^2=u\),
\begin{equation}\label{ld:eq:excess}
 W_t\,g(t;u)=\frac{\tau_t}{2}\,\E|\delta_t|^2\,(1+h),\qquad
 1+h=\frac{(1+\rho\sigma C)^2}{1-uC},\qquad
 H:=\frac{\tau_t}{2}\,u\,h ,
\end{equation}
with \(C=C(T-t)\). The same flow is the cost of each instant without
access under any schedule, and \(h\) does not depend on \(\hat m_t\),
\(\bar m\) or \(W_t\).
\end{corollary}

\begin{proof}
Apply Theorem~\ref{ld:thm:add} to \(\mathcal A=[t,T]\) and
\(\mathcal A'=[t+dt,T]\) from date \(t\) on.
\end{proof}

\begin{proposition}[variance representation and decomposition]\label{ld:prop:var}
\(g=\tfrac\gamma2\widetilde{\Var}(\pi^I)\), where \(\pi^I\) is the
informed portfolio weight and the variance is taken under the posterior
\(N(\hat m,u)\) weighted by \(e^{f^I}\). Under that law \(m\) has
variance \(\tilde u=u/(1-uC)\), and
\(\pi^I-\tE\pi^I=\gamma^{-1}(1+\rho\sigma C)(m-\tE m)\). Hence
\begin{equation}\label{ld:eq:decomp}
 h=\underbrace{\frac{uC}{1-uC}}_{h_{\mathrm w}}
 +\underbrace{\frac{(1+\rho\sigma C)^2-1}{1-uC}}_{h_{\mathrm h}} .
\end{equation}
The term \(h_{\mathrm w}\) has the sign of \(1-\gamma\). It is present
without any hedging demand (\(\rho=0\)) and comes from the weighting:
the fee is paid out of wealth whose marginal value depends on the
forecast. The term \(h_{\mathrm h}\) is the hedging term. In the
notation of Theorem~\ref{lp:thm:hedge} on exposure news, with increment
\(\tilde\delta=m-\tE m\), the informed position responds as if the
buyer's exposure moved by \(-\varkappa\tau\tilde\delta\) with
\(\varkappa=\rho\sigma C\), and
\(\tfrac{\tau}{2}\tE|\tilde\delta|^2((1+\varkappa)^2-1)\) is exactly the
excess of that theorem. When \(\varkappa>0\), which is the case
\(\rho(1-\gamma)>0\), this is the configuration in which that theorem's
upper bound is attained.
\end{proposition}

\begin{proof}
Proposition~\ref{ld:prop:gen} and Lemma~\ref{ld:lem:link}.
\end{proof}

\begin{proposition}[fee for access over the whole horizon]\label{ld:prop:bundle}
Let Assumption~\ref{ld:ass:wp} hold with \(u_0=v>0\) the stationary
variance \eqref{ld:eq:vstat} (so \(T<\theta^*\) and \(1-vC(\theta)>0\) on
\([0,T]\)). A buyer who otherwise never has access pays the fraction
\(1-e^{-\Gamma(T)}\) of her wealth at date \(0\) for access over
\([0,T]\), with
\begin{align}
 \Gamma(T)=\int_0^Tg\,dt
 &=\Big[\frac{v}{2\gamma}+\frac{k-av}{2}-\frac{b^2k}{2\gamma r}\Big]T
 +\frac{b^2}{2\gamma r}\log\Big(\cosh\eta T+\frac k\eta\sinh\eta T\Big)
 \notag\\
 &\quad-\frac12\log\Big(\cosh\eta T+\frac{k-av}{\eta}\sinh\eta T\Big),
 \label{ld:eq:Gamma}
\end{align}
read as in Lemma~\ref{ld:lem:ko} with \(\eta=i|\eta|\) (that is,
\(\cos(|\eta|T)\) and \(\sin(|\eta|T)/|\eta|\)) when \(\eta^2<0\) and as
\(1+kT\) and \(1+(k-av)T\) when \(\eta=0\); both logarithmic arguments
remain strictly positive on \([0,T]\) under Assumption~\ref{ld:ass:wp}.
In particular \(1-e^{-\Gamma(T)}\le\Gamma(T)\), and the quadratic
benchmark is \(\Gamma_0(T)=vT/(2\gamma)\).
\end{proposition}

\begin{proof}
By Theorem~\ref{ld:thm:add} the fee is \(1-e^{-\Gamma}\) with
\(\Gamma=\int_0^Tg(t;v)\,dt\). With
\(N_j(\theta)=\eta\cosh\eta\theta+k_j\sinh\eta\theta\) and \(k_1=k\),
\(k_2=k-av\), \(k_3=k+ab\), formula \eqref{ld:eq:Cclosed} gives
\(1+bC=N_3/N_1\) and \(1-vC=N_2/N_1\), so \(N_1(\theta)/\eta\) and
\(N_2(\theta)/\eta\) are positive on \([0,T]\) under
Assumption~\ref{ld:ass:wp} and the integrand is
\(\tfrac{v}{2\gamma}N_3^2/(N_1N_2)\). The three quadratic forms
\(N_1N_2\), \(N_1'N_2\), \(N_1N_2'\) in \((\cosh,\sinh)\) span the
quadratic forms, and evaluating at the zeros of \(N_1\) and of \(N_2\)
gives
\(N_3^2=\alpha N_1N_2+\tfrac{\beta_1}{\eta}N_1'N_2+\tfrac{\beta_2}{\eta}N_1N_2'\)
with
\(\beta_1=\eta(k_1-k_3)^2/((k_1^2-\eta^2)(k_1-k_2))=\eta b^2/(vr)\),
\(\beta_2=\eta(k_2-k_3)^2/((k_2^2-\eta^2)(k_2-k_1))\) and
\(\alpha=1-(\beta_1k_1+\beta_2k_2)/\eta\). Here
\(k_2^2-\eta^2=a\,(r-2kv+av^2)\) and
\(r-2kv+av^2=a(b+v)^2+\sigma^2-2\kappa v=(b+v)^2/\gamma\) by
stationarity, so \(\beta_2=-\eta\gamma/v\). Integrate
\(\alpha+\tfrac{\beta_1}{\eta}N_1'/N_1+\tfrac{\beta_2}{\eta}N_2'/N_2\).
\end{proof}

\begin{proposition}[the cost of a lapse]\label{ld:prop:lapse}
A buyer with access on \([0,s]\) and on \([s+\ell,T]\) loses, relative
to permanent access,
\[
 \int_0^\ell g\big(s+x;u(x)\big)\,dx
 =\frac{(1+\rho\sigma C(T-s))^2\,\sigma^2(1-\rho^2)}{4\gamma}\,\ell^2
 +O(\ell^3)
\]
in logarithmic certainty equivalent, where \(u(x)\) is the variance
started from zero. In particular the datewise value of access to a buyer
who remembers the last forecast is zero.
\end{proposition}

\begin{proof}
Theorem~\ref{ld:thm:add} with \(u(x)=\sigma^2(1-\rho^2)x+O(x^2)\).
\end{proof}

This is the continuous-time form of the remark on the cost of exit after
Theorem~M. A fee flow charged to subscribers who keep their memory
cannot be justified date by date. It is justified by the bundled
comparison, and \eqref{ld:eq:ce} is that comparison in closed form. The
datewise form of Theorem~M applies to buyers whose alternative at each
date is public information, for instance new entrants, or advice that is
delivered as a position and not as a forecast.

\subsubsection*{The sign of the excess}

\begin{theorem}[sign theorem]\label{ld:thm:sign}
Let \(u>0\), \(\theta=T-t>0\), \(C=C(\theta)\) and \(1-uC>0\). Then
\begin{equation}\label{ld:eq:h}
 h=\frac{C\,D}{1-uC},\qquad D=u+2\rho\sigma+\rho^2\sigma^2C,
 \qquad \sgn h=\sgn(1-\gamma)\,\sgn D .
\end{equation}
\begin{enumerate}
\item Let \(\gamma>1\). If \(\rho\ge0\) then \(h<0\): Law~I holds
strictly at every horizon. If \(\rho<0\) and \(u\le2|\rho|\sigma\) then
\(h>0\) at every horizon: Law~I fails. If \(\rho<0\) and
\(u>2|\rho|\sigma\) then \(h<0\) for \(\theta<\theta_0\) and \(h>0\) for
\(\theta>\theta_0\), where
\(\rho^2\sigma^2|C(\theta_0)|=u-2|\rho|\sigma\), and \(\theta_0=\infty\)
if \(\rho^2\sigma^2|C_\infty|\le u-2|\rho|\sigma\).
\item Let \(\gamma<1\) and \(\theta<\theta^*\). If \(\rho\ge0\), or
\(\rho<0\) and \(u\ge2|\rho|\sigma\), then \(h>0\). If \(\rho<0\) and
\(u<2|\rho|\sigma\) then \(h<0\) for \(\theta<\theta_0\) and \(h>0\) for
\(\theta>\theta_0\), where
\(\rho^2\sigma^2C(\theta_0)=2|\rho|\sigma-u\), if such a \(\theta_0\)
exists before \(\theta^*\).
\item At the stationary variance and \(\rho<0\),
\(v<2|\rho|\sigma\) if and only if \(4\kappa|\rho|>\sigma(1-\rho^2)\).
\item As \(\theta\to0\),
\(h=\frac{1-\gamma}{\gamma}\,\theta\,(u+2\rho\sigma)+O(\theta^2)\). As
\(\gamma\to1\) with the other parameters fixed, \(h\to0\) at every
horizon.
\item For \(\gamma>1\) and \(\rho<0\),
\(1+h\le(1+|\rho|\sigma|C_\infty|)^2\), and \(1+h\) converges as
\(\theta\to\infty\) to \((1+\rho\sigma C_\infty)^2/(1-uC_\infty)\) with
\(C_\infty=a/(\eta+\kappa-a\rho\sigma)\).
\end{enumerate}
In every case \(h\) changes sign at most once in \(\theta\).
\end{theorem}

\begin{proof}
\((1+bC)^2-(1-uC)=C(u+2b+b^2C)\) gives \eqref{ld:eq:h}, and
\(\sgn C=\sgn(1-\gamma)\) by Lemma~\ref{ld:lem:ko}. The function
\(\theta\mapsto D\) is monotone because \(C\) is, which gives the last
statement. (i) If \(\rho\ge0\), then \(1+bC>0\) by
Lemma~\ref{ld:lem:ko}, so \(D=u+b(2+bC)\ge u>0\) and \(h<0\). If
\(\rho<0\) then \(D=u-2|b|-b^2|C|\) is decreasing in \(\theta\) from
\(u-2|b|\), and the three cases follow. (ii) Now \(C>0\) is increasing
and \(D=u+2b+b^2C\). For \(\rho\ge0\), \(D\ge u>0\). For \(\rho<0\),
\(D\) increases from \(u-2|b|\). (iii) \(v\) is the positive root of
\(x^2+2(\kappa+b)x-\sigma^2(1-\rho^2)\), so \(v<2|b|\) if and only if
the polynomial is positive at \(2|b|\), that is,
\(4\kappa|b|>\sigma^2(1-\rho^2)\). (iv) \(C=a\theta+O(\theta^2)\); for
\(\gamma\to1\), \(a\to0\) and \(C\to0\) by \eqref{ld:eq:Cclosed}. (v)
\(1-uC\ge1\) and \(0<bC\le|b||C_\infty|\).
\end{proof}

\begin{remark}[reading the signs]
With \(\gamma>1\) and \(\rho<0\), high expected returns arrive after low
realized returns, the informed buyer holds more of the asset than the
myopic rule prescribes, and her position responds to the forecast with
slope \((1+\rho\sigma C)/\gamma>1/\gamma\). The report is worth more
than the quadratic law allows because it moves a larger position. The
weighting term works against this and wins only when the forecast is
close to unpredictable from returns (\(u>2|\rho|\sigma\)) and the
horizon is short. With \(\rho\ge0\) both terms lower the value.
\end{remark}

\begin{remark}[continuous time does not remove the excess]\label{ld:rem:ct}
The one-period expansion gives the quadratic law with a relative error
of order \(\sqrt h\) in the holding period \(h\). Part~(iv) shows that
for a persistent forecast the relative excess is of first order in the
remaining horizon of the buyer and does not vanish as the trading
interval does. The statement that the quadratic law is exact in
continuous time is therefore correct for \(\gamma=1\) and for a buyer at
her horizon, and not in general.
\end{remark}

Table~\ref{ld:tab:h} reports \(1+h\) at the stationary variance. With
parameters of the order used for monthly data in the predictability
literature (\(\kappa=0.0226\), \(\sigma=0.0189\), \(\rho=-0.935\)) and
\(\gamma=5\), the stationary variance is \(v=0.00339\) and
\(1+h=1.29\), \(2.38\) and \(2.48\) at remaining horizons of one year,
ten years and in the limit. These values are an illustration and not a
calibration.

\begin{table}[!htbp]
\centering\small
\begin{tabular}{@{}llrrrr@{}}
\toprule
\(\theta\) & \(\gamma\) & \(\rho=-0.9\) & \(\rho=-0.5\) & \(\rho=0\) & \(\rho=0.5\)\\
\midrule
1 & 0.8 & 0.9304 & 0.9731 & 1.0174 & 1.0598\\
  & 2   & 1.1676 & 1.0580 & 0.9673 & 0.8971\\
  & 5   & 1.2914 & 1.0958 & 0.9490 & 0.8443\\
  & 20  & 1.3615 & 1.1156 & 0.9401 & 0.8199\\
5 & 0.8 & 0.8654 & 0.9451 & 1.0385 & 1.1428\\
  & 2   & 1.4478 & 1.1311 & 0.9368 & 0.8180\\
  & 5   & 1.9641 & 1.2272 & 0.9053 & 0.7443\\
  & 20  & 2.3764 & 1.2816 & 0.8910 & 0.7135\\
\(\infty\) & 0.8 & 0.8605 & 0.9425 & 1.0411 & 1.1575\\
  & 2   & 1.5057 & 1.1395 & 0.9347 & 0.8147\\
  & 5   & 2.2259 & 1.2440 & 0.9030 & 0.7415\\
  & 20  & 2.9941 & 1.3039 & 0.8887 & 0.7110\\
\bottomrule
\end{tabular}
\caption{The ratio \(1+h\) of the datewise value of access to the
quadratic benchmark \(v/(2\gamma)\), at the stationary variance, for
\(\kappa=0.30\) and \(\sigma=0.25\). Computed from \eqref{ld:eq:Cclosed}
and \eqref{ld:eq:excess}.}
\label{ld:tab:h}
\end{table}

\subsubsection*{Consequences for Theorem M}

\begin{corollary}[Law I with effective tolerance]\label{ld:cor:M}
Consider buyers \(u\) with relative risk aversion \(\gamma_u\), wealth
\(W_u\) and remaining horizon \(\theta_u\) in the economy
\eqref{ld:eq:model}, whose alternative at the date in question is public
information with variance \(V\), and who buy the complete report. Their
datewise gain is exactly \(g^u=\tfrac12 w_u(1+h_u)V\) with
\(w_u=W_u/\gamma_u\) and \(h_u\) given by \eqref{ld:eq:h}. Under the
participation and financing hypotheses of Theorem~M,
\[
 2\,\E[C\mid\mathcal F]\le
 \E\Big[\sum_uw_u(1+h_u)\,\Big|\,\mathcal F\Big]\,V ,
\]
with equality under binding participation and exact financing. The
instrumental-value hypothesis of Theorem~M holds for buyer \(u\) if and
only if \(h_u\le0\). It is a theorem for \(\gamma_u>1\) and
\(\rho\ge0\), and it is false at every horizon for \(\gamma_u>1\),
\(\rho<0\) and \(4\kappa|\rho|>\sigma(1-\rho^2)\) at the stationary
variance. For \(\gamma_u>1\) the law holds for all buyers with the
constant \(\tfrac12\) replaced by
\(\tfrac12(1+|\rho|\sigma|C_\infty|)^2\) when \(\rho<0\), with
\(C_\infty\) evaluated at \(\gamma_u\).
\end{corollary}

\begin{proof}
Corollary~\ref{ld:cor:date} and Theorem~\ref{ld:thm:sign}; the
aggregation is that of Theorem~M with \(w_u\) replaced by
\(w_u(1+h_u)\), which is deterministic.
\end{proof}

Law~I therefore survives in the dynamic economy as a statement about
effective risk tolerance \(w_u(1+h_u)\). The noise floor and the joint
budget inherit the law through the aggregate tolerance \(T^I\). For
power buyers with a horizon the quantity that enters is
\(\sum_uw_u(1+h_u)\), which exceeds \(T^I\) in the negative-correlation
regime (\(\gamma_u>1\), \(\rho<0\)) that the predictability literature
treats as typical. In that case the floors derived from Law~I with
tolerance \(T^I\) are too high by the factor \(\sum_uw_u(1+h_u)/T^I\),
and remain valid as stated when \(T^I\) is replaced by the effective
tolerance.

\subsection{Discrete reports: the normalisation and the logarithmic constant}
\label{ld:sec:norm}

\subsubsection*{Which norms the proof of Theorem M admits}

For a positive definite matrix \(N\) write \(|x|_N^2=x^\top N^{-1}x\).
Let \(X\) be the payoff vector over the period of the report, \(m\) the
forecast target, \(\mathcal F\) public information and
\(\mathcal G^u\supseteq\mathcal F\) the information of buyer \(u\).
Three covariances are available:
\[
 N_{\mathrm{res}}=\Cov(X\mid m),\qquad
 N_u=\Cov(X\mid\mathcal G^u),\qquad
 N_0=\Cov(X\mid\mathcal F).
\]
The phrase ``drifts in units of identity return covariance'' in the
statement of Theorem~M refers to \(N_{\mathrm{res}}\): returns are the
drift plus noise of identity covariance.

\begin{proposition}[admissible norms]\label{ld:prop:norm}
\begin{enumerate}
\item Let \(N_u\) be \(\mathcal G^u\)-measurable. Then
\(\E[w_u|\delta|^2_{N_u}\mid\mathcal G^u]=w_u|\delta^u|^2_{N_u}
+\E[w_u|\delta-\delta^u|^2_{N_u}\mid\mathcal G^u]\). Hence, if
\(g^u\le w_u|\delta^u|^2_{N_u}/2\) for each buyer, the realized
inequality \(2C\le\sum_uw_u|\delta^u|^2_{N_u}\) of Theorem~M holds with
a different norm for each buyer.
\item The public form
\(2\E[C\mid\mathcal F]\le\E[T^I|\delta|^2_N\mid\mathcal F]\) and its
corollary \(T^IV_N\ge2C\) for public \(T^I\) and \(C\), with
\(V_N=\E[|\delta|_N^2\mid\mathcal F]\), hold when one norm \(N\) is
common to all buyers and \(\mathcal F\)-measurable. With buyer-specific
norms the right side is
\(\E[\sum_uw_u|\delta|^2_{N_u}\mid\mathcal F]\), which is not a product
of tolerance and one public variance.
\item When the three covariances are nonrandom,
\(N_{\mathrm{res}}\preceq N_u\preceq N_0\) and
\(|x|_{N_{\mathrm{res}}}\ge|x|_{N_u}\ge|x|_{N_0}\). The hypothesis of
Theorem~M is weakest in residual units and strongest in public units.
For a complete report \(N_u=N_{\mathrm{res}}\).
\item For a diffusion over an instant \(dt\) the three covariances are
\(I\,dt+o(dt)\) and all normalisations agree.
\item Let the state space be finite with public probabilities \(q_i>0\),
let \(X\) be the excess payoffs of the Arrow securities of all states
but one, and let the report have posterior \(P_S\). Then \(N_0\) is
nonrandom, \(|\delta_S|^2_{N_0}=\chi^2(P_S\Vert q)\), and
\(|\delta_S|^2_{N_S}=\chi^2(q\Vert P_S)\), where \(N_S=\Cov(X\mid S)\)
in general depends on the realized signal and is singular when the
report excludes a state. The residual covariance is zero when the
forecast target is the state, and it is the covariance \(N_S\) of the
finest report when the target is a posterior.
\end{enumerate}
\end{proposition}

\begin{proof}
(i) The cross term is
\(2w_u(\delta^u)^\top N_u^{-1}\E[\delta-\delta^u\mid\mathcal G^u]=0\);
sum the payment and value bounds as in the proof of Theorem~M. (ii) is
the same proof followed by conditioning on \(\mathcal F\), which
requires \(N^{-1}\) to pass through the conditional expectation and the
sum. (iii) The law of total covariance gives
\(N_0=\E[N_u\mid\mathcal F]+\Cov(\E[X\mid\mathcal G^u]\mid\mathcal F)\)
and the analogous relation between \(N_u\) and \(N_{\mathrm{res}}\), and
inversion reverses the Loewner order. (iv) Conditioning changes the
drift and not the quadratic variation. (v) For a zero-cost payoff \(Y\),
a linear combination of the coordinates of \(X\),
\(\E_{P_S}Y=\E_q[(\ell-1)Y]\) with \(\ell=P_S/q\). The squared norm
\(|\delta_S|^2_{N}\) is the supremum of \((\E_{P_S}Y)^2/\Var_N(Y)\).
Under the public variance the Cauchy--Schwarz inequality gives
\(\chi^2(P_S\Vert q)\), attained at \(Y=\ell-1\). Under the conditional
variance, when \(P_S(i)>0\) for every \(i\), minimising \(\E_{P_S}Y^2\)
subject to \(\E_{P_S}Y=1\) and \(\E_qY=0\) gives
\(Y=\alpha+\beta q/P_S\) and the value \(1+1/\chi^2(q\Vert P_S)\) (when
\(P_S(i)=0\) for some \(i\), the zero-cost payoff
\(Y=1_{\{i\}}/q_i-1\) has \(\Var_{P_S}(Y)=0\) and \(\E_{P_S}Y=-1\), so
both \(|\delta_S|^2_{N_S}\) and \(\chi^2(q\Vert P_S)\) are infinite).
The conditional covariance of the Arrow payoffs is
\(\operatorname{diag}(P_S)-P_SP_S^\top\) restricted to the retained
coordinates. It varies with \(S\) except in symmetric cases such as two
equally likely states with posteriors \(\tfrac12\pm d\).
\end{proof}

\begin{corollary}[the normalisation of Theorem M for discrete reports]
\label{ld:cor:normM}
For reports of positive size on a finite state space, the public form of
Theorem~M, the capacity averages derived from it and every statement
that uses the public variance \(V\) are statements in the public norm
\(N_0\), with \(|\delta^u|^2=\chi^2(P^u\Vert q)\). In that norm the
space of increments is \(L^2(q)\), the increment of a coarser report is
the orthogonal projection of the increment of a finer one, and the
projection lemma of Theorem~M holds as stated. In the informed norm the
realized inequality can still be written, but the norm changes with the
buyer and with the signal, there is no projection identity across
buyers, and no public variance \(V\).
\end{corollary}

The two normalisations disagree about which preference classes satisfy
the law. For exponential utility with a Gaussian signal the fee is
\(\tfrac\tau2\log(1+\omega)\), which is below \(\tfrac\tau2\omega\) in
informed units and exceeds the public-unit bound
\(\tfrac\tau2\omega/(1+\omega)\) by a factor
\((1+\omega)\log(1+\omega)/\omega\) that is unbounded in \(\omega\). For
logarithmic utility the order is reversed: a constant exists in public
units and none exists in informed units. No single normalisation makes
the constant \(\tfrac12\) true in both classes, and no single
normalisation admits any constant in both.

\subsubsection*{The sharp constant for logarithmic utility}

Let \(\varphi(t)=t\log t-t+1\), \(\psi(t)=\varphi(t)/(t-1)^2\) with
\(\psi(1)=\tfrac12\), and
\[
 L(x)=-\frac{(1-x)\log(1-x)}{x},\qquad
 K(q)=\sup_{P\ne q}\frac{\KL(P\Vert q)}{\chi^2(P\Vert q)} .
\]

\begin{theorem}[logarithmic utility in the public norm]\label{ld:thm:log}
Let the state space be finite with public probabilities \(q_i>0\) equal
to the state prices, and let a buyer with \(u=\log\), wealth \(w\) and
tolerance \(\tau=w\) buy a report with posteriors \(P_S\),
\(\E P_S=q\). Write \(I=\E\,\KL(P_S\Vert q)\) and
\(D=\E\,\chi^2(P_S\Vert q)\), the mean square increment in the norm of
Corollary~\ref{ld:cor:normM}. Then \(V_{\mathrm{info}}=\tau(1-e^{-I})\),
and:
\begin{enumerate}
\item \(V_{\mathrm{info}}\le\tau K(q)\,D\) for every report with prior
\(q\), and \(K(q)\) is the smallest constant with this property.
\item \(L(q_{\min})\le K(q)<1\), where \(q_{\min}=\min_iq_i\le\tfrac12\).
The function \(L\) decreases from \(1\) at \(0\) to \(\log2\) at
\(\tfrac12\). Hence \(K(q)\ge\log2>\tfrac12\) for every prior: the
constant \(\tfrac12\) fails for every prior, by a factor between
\(2\log2\) and \(2\), and \(\sup_qK(q)=1\) is not attained.
\item For two states \(K(q)=L(q_{\min})\), attained by the report that
excludes the less likely state.
\item For any number of states, every posterior with
\(\chi^2(P\Vert q)\ge q_{\min}/(1-q_{\min})\) has
\(\KL(P\Vert q)\le L(q_{\min})\chi^2(P\Vert q)\), with equality for the
posterior that excludes a least likely state.
\item If the likelihood ratios satisfy \(P_S(i)/q_i\ge\lambda\) almost
surely, then \(V_{\mathrm{info}}\le\tau\,\psi(\lambda)\,D\), and
\(\psi\) decreases from \(1\) at \(0\) to \(\tfrac12\) at \(1\).
\item For logarithmic buyers with \(\mathcal G^u\)-measurable active
tolerances \(w_u=b_u\tau_u\) (as in Theorem~M) and reports that are
coarsenings of a report with posteriors \(P_S\), under the participation
and financing hypotheses of Theorem~M,
\[
 \E[C\mid\mathcal F]\le K(q)\,\E\Big[\sum_uw_u\chi^2(P^u\Vert q)\,\Big|\,
 \mathcal F\Big]\le K(q)\,\E\big[T^I\chi^2(P_S\Vert q)\mid\mathcal F\big].
\]
\end{enumerate}
\end{theorem}

\begin{proof}
The informed buyer holds wealth \((w-\pi)P_S(i)/q_i\) in state \(i\) and
the uninformed buyer holds cash, so indifference reads
\(\log(w-\pi)+I=\log w\).

(i) \(1-e^{-I}\le I=\E\KL(P_S\Vert q)\le K(q)\,\E\chi^2(P_S\Vert q)\).
For sharpness fix \(P^*\ne q\) and let the report give posterior \(P^*\)
with probability \(\alpha\) and \((q-\alpha P^*)/(1-\alpha)\) otherwise,
which is a probability vector for small \(\alpha\) because \(q_i>0\).
The second posterior has likelihood ratios \(1+O(\alpha)\) and
contributes \(O(\alpha^2)\) to \(I\) and to \(D\). So
\(I=\alpha\KL(P^*\Vert q)+O(\alpha^2)\),
\(D=\alpha\chi^2(P^*\Vert q)+O(\alpha^2)\),
\(V_{\mathrm{info}}/\tau=I+O(\alpha^2)\), and the ratio
\(V_{\mathrm{info}}/(\tau D)\) tends to
\(\KL(P^*\Vert q)/\chi^2(P^*\Vert q)\).

(ii) With \(\ell_i=P(i)/q_i\), \(\KL=\sum_iq_i\varphi(\ell_i)\) and
\(\chi^2=\sum_iq_i(\ell_i-1)^2\). From \(\log t\le t-1\),
\(\varphi(t)\le(t-1)^2\) with equality only at \(t\in\{0,1\}\). Equality
in the sum would force every \(\ell_i\) into \(\{0,1\}\), and
\(\sum_iq_i\ell_i=1\) then forces \(P=q\). So the ratio is below one at
every \(P\ne q\). It is continuous on the simplex minus \(q\) and tends
to \(\tfrac12\) at \(q\), so its supremum is either \(\tfrac12\) or
attained, and in both cases below one. For the lower bound let \(P\) be
\(q\) conditioned on the complement of a least likely state. Then
\(\KL=-\log(1-q_{\min})\) and \(\chi^2=q_{\min}/(1-q_{\min})\), with
ratio \(L(q_{\min})\). With \(y=1-x\), \(L=-y\log y/(1-y)\) has
derivative \((y-1-\log y)/(1-y)^2\ge0\) in \(y\).

(iii) Let \(q=(q_1,1-q_1)\) with \(q_1\le\tfrac12\), \(P=(p,1-p)\), and
\(J(p)=\KL(P\Vert q)\). Then \(\chi^2=(p-q_1)^2/(q_1(1-q_1))\) and
\(\frac{d}{dp}\,J/(p-q_1)^2=F(p)/(p-q_1)^3\) with
\(F=(p-q_1)J'-2J\). Here \(F(q_1)=F'(q_1)=0\) and
\(F''=(p-q_1)J'''=(p-q_1)(2p-1)/(p^2(1-p)^2)\). On \((0,q_1)\),
\(F''>0\), so \(F'<0\) and \(F>0\), and the ratio decreases in \(p\):
its supremum on this side is the value \(L(q_1)\) at \(p=0\). On
\((q_1,1)\), \(F''\le0\) up to \(p=\tfrac12\) and \(F''\ge0\) after, so
\(F\) is negative and then possibly positive, the ratio decreases and
then increases, and its supremum on this side is the larger of its limit
\(\tfrac12\) at \(q_1\) and its value \(L(1-q_1)\) at \(p=1\). Since
\(L\) is decreasing and at least \(\log2\) on \((0,\tfrac12]\), the
overall supremum is \(L(q_1)\).

(iv) Jensen's inequality gives \(\KL\le\log(1+\chi^2)\), the function
\(x\mapsto\log(1+x)/x\) is decreasing, and its value at
\(q_{\min}/(1-q_{\min})\) is \(L(q_{\min})\).

(v) Taylor's formula with integral remainder gives
\(\psi(t)=\int_0^1(1-s)/(1+s(t-1))\,ds\), which is decreasing in \(t\).
Hence \(\KL=\sum_iq_i(\ell_i-1)^2\psi(\ell_i)\le\psi(\lambda)\chi^2\).

(vi) Each buyer pays at most \(w_u(1-e^{-I_u})\le w_uK(q)D_u\) in
expectation given \(\mathcal F\); sum, use financing, and apply the
orthogonal projection of Corollary~\ref{ld:cor:normM} conditionally on
\(\mathcal G^u\) using the \(\mathcal G^u\)-measurability of \(w_u\).
\end{proof}

\begin{numresult}\label{ld:num:K}
For \(3\le n\le6\) states and 100 random priors, a search over random
posteriors, all conditional posteriors \(q(\cdot\mid A)\) and local
optimisation from random starting points finds no posterior with
\(\KL/\chi^2>L(q_{\min})\). By part~(iv) of Theorem~\ref{ld:thm:log} a
counterexample to \(K(q)=L(q_{\min})\) would have to satisfy
\(\chi^2(P\Vert q)<q_{\min}/(1-q_{\min})\). This search is superseded:
\(K(q)=L(q_{\min})\) is proved for every finite state space in
Theorem~\ref{lv:thm:K}.
\end{numresult}

\begin{remark}[informed units]
In the informed norm the increment is \(\chi^2(q\Vert P_S)\) and no
constant exists: for two states and a rare report with posterior
\((\tfrac12,\tfrac12)\) the limiting ratio of \(V_{\mathrm{info}}\) to
\(\tfrac\tau2\E\chi^2(q\Vert P_S)\) is
\(-\log(4q_1(1-q_1))/(1-2q_1)^2\), which is \(3.362\) at
\(q_1=10^{-2}\), \(7.83\) at \(q_1=10^{-4}\) and unbounded as
\(q_1\to0\). The same reports have ratio \(0.133\) at \(q_1=10^{-2}\) in
public units. These are the numbers of Remark~\ref{lp:rem:logunits} in
Section~\ref{lp:sec}, recomputed here independently.
\end{remark}

\begin{remark}[lumpy and diffusive reports]\label{ld:rem:lumpy}
For \(\gamma=1\) the informed value function has \(C=0\), and both the
limit \(\gamma\to1\) of \eqref{ld:eq:g} and the direct computation for
logarithmic utility give \(g=u/2\) at every horizon: for a logarithmic
buyer and a diffusive forecast the quadratic law is an identity in
continuous time, in every normalisation. The failure of the constant
\(\tfrac12\) for logarithmic utility in Theorem~\ref{ld:thm:log} is
therefore a property of reports of positive size, largest for reports
that exclude an unlikely state. The failure for power utility in
Theorem~\ref{ld:thm:sign} is a property of the horizon and is present
for reports of infinitesimal size. The two corrections are separate, and
both are needed before the instrumental-value hypothesis can be replaced
by a theorem for a general buyer.
\end{remark}

\subsection{Verification}

The verification program distributed with this edition in the directory
\nolinkurl{verification/generators/v370_law1_dynamic} runs 28 checks, all
of which pass. For the dynamic part it compares the closed form
\eqref{ld:eq:Cclosed} with the Riccati equation to 25 digits; solves the
Hamilton--Jacobi--Bellman system segment by segment for 108 combinations
of parameters, priors and access schedules, with the Gaussian averaging
at each entry, and compares all three coefficients with
Theorem~\ref{ld:thm:add} (largest discrepancy \(1.2\times10^{-14}\));
differentiates the directly computed value in the start date of access
and compares with \eqref{ld:eq:g}; evaluates the weighted variance of
Proposition~\ref{ld:prop:var} by quadrature; evaluates the left side of
\eqref{ld:eq:gen} by finite differences; tests every clause of
Theorem~\ref{ld:thm:sign} on about 39{,}000 random parameter draws and
the single sign change on about 3{,}000; compares \eqref{ld:eq:Gamma}
with quadrature to 30 digits; and checks by simulation with a fixed seed
that the informed policy attains \(e^{f^I}\) and that the uninformed
value equals the dual value \(\gamma\log\E\,\xi_T^{1-1/\gamma}\) of the
complete market seen by the uninformed buyer. The last two checks do not
use the Hamilton--Jacobi--Bellman equation of the uninformed problem.
For the second part the program checks the two chi-square identities of
Proposition~\ref{ld:prop:norm} on random priors and posteriors, the
projection identity, the fee of the logarithmic buyer by direct
optimisation, every part of Theorem~\ref{ld:thm:log}, and Numerical
result~\ref{ld:num:K}. Simulation checks are statistical and all others
are deterministic floating-point or multiprecision computations without
interval certificates.

\subsection{Scope and open points}

\begin{enumerate}
\item Verification of optimality on schedules is assumed in this section
(Assumption~\ref{ld:ass:wp}) and proved in Theorem~\ref{lv:thm:ver} for
every \(\gamma>0\), \(\gamma\ne1\), by a supermartingale argument with
the jumps at the dates of entry treated separately.
\item The buyer consumes at \(T\) only. With intermediate consumption
the value function is a mixture over horizons and \(h\) becomes an
average of the present formula over the consumption profile; that case
is not treated.
\item One asset and one scalar forecast. Proposition~\ref{ld:prop:gen}
extends to vector Ornstein--Uhlenbeck forecasts with the matrix
filtering equation, but the sign theorem then depends on the geometry of
the loading matrices and is not stated.
\item The buyer is a price taker and the forecast is exogenous. No
equilibrium is solved, and Corollary~\ref{ld:cor:M} is conditional on
the participation and financing hypotheses of Theorem~M.
\item \(K(q)=L(q_{\min})\) is proved here for two states and in
Theorem~\ref{lv:thm:K} for every finite number of states.
\item The relation to \citet{brendle2006} was checked from the abstract
and from citing papers only; the relation to \citet{colanerietal2021}
was checked from the preprint. A full comparison of the fee formula
\eqref{ld:eq:Gamma} with their closed form for the value of the whole
path has not been made; the two should agree.
\end{enumerate}
\par\endgroup

% ===== module lv: verification on access schedules, the sharp logarithmic constant, the symmetric binary report (continues Section 1.6, module ld) =====
\begingroup
\providecommand{\E}{}\renewcommand{\E}{\mathbb E}
\providecommand{\KL}{}\renewcommand{\KL}{D_{\mathrm{KL}}}
\providecommand{\cH}{}\renewcommand{\cH}{\mathcal H}
\providecommand{\Ex}{}\renewcommand{\Ex}{\mathcal E}
\providecommand{\tE}{}\renewcommand{\tE}{\widetilde{\E}}
\section[Verification on access schedules and the sharp logarithmic constant]{Verification on access schedules, the sharp logarithmic constant on a finite state space, and the symmetric binary report}\label{lv:sec}

Sections~\ref{lp:sec} and~\ref{ld:sec} left three statements short of a proof. The value
of an access schedule (Theorem~\ref{ld:thm:add}) was derived from the
Hamilton--Jacobi--Bellman system under the hypothesis that the
exponential-quadratic solution is the value function
(Assumption~\ref{ld:ass:wp}, last clause). The identity
\(K(q)=L(q_{\min})\) for the logarithmic buyer was proved for two states
and was a numerical finding for three to six (Numerical
result~\ref{ld:num:K}). And the inequality
\(\tau(1-e^{-I(d)})\le2\tau d^2\) for the symmetric binary report was
stated without proof in Example~\ref{lp:ex:binary}. Each of the three is a
point at which the quadratic law of Law~I could have failed silently:
if the candidate value function were not the value, the datewise excess
of Theorem~\ref{ld:thm:sign} would be a property of a formula and not
of a buyer; and if \(K(q)\) exceeded \(L(q_{\min})\) for some prior, the
constant in the public norm would be unknown for every state space with
more than two states.

All three are proved here. The verification argument uses a state-price
density built from the candidate itself: it turns every wealth process
into a supermartingale and the candidate wealth into a martingale, and
the only integrability that has to be checked is that of an exponential
whose integrand is affine in a Gaussian state. No integrability is
imposed on the buyer's strategies. The remaining condition of
Assumption~\ref{ld:ass:wp}, \(1-u_tC(T-t)>0\) along the schedule,
reduces to its value at date \(0\) (Lemma~\ref{lv:lem:pos}). The
logarithmic constant is obtained from the optimality conditions of the
ratio on the simplex, which leave at most one small likelihood ratio and
one common value for the others, and a sign window of one scalar
function. The binary inequality follows from the signs of the
coefficients of a power series.

\subsection{Verification on an access schedule}\label{lv:sec:ver}

\subsubsection*{Setting}
The model is \eqref{ld:eq:model} with the notation of
Section~\ref{ld:sec:dyn}: \(a=(1-\gamma)/\gamma\), \(b=\rho\sigma\),
\(\gamma>0\), \(\gamma\ne1\), and \((m_0,B,Z)\) live on a probability
space with \(m_0\sim N(\hat m_0,u_0)\), \(u_0\ge0\), independent of the
Brownian motions \(B,Z\), whose correlation is \(\rho\in[-1,1]\). An
access schedule \(\mathcal A\subseteq[0,T]\) is a finite union of closed
intervals (single points are allowed). The buyer's filtration
\((\cH_t)\) is generated by the returns up to \(t\) and the values
\(m_r\), \(r\in\mathcal A\cap[0,t]\), completed. Write \(\cH_{s-}\) for
the information just before a left endpoint \(s\) of a component of
\(\mathcal A\) (\(\cH_{0-}\) is trivial). A strategy is an
\((\cH_t)\)-progressively measurable \(\pi\) with
\(\int_0^T\pi_t^2\,dt<\infty\) almost surely; its wealth is
\[
 W_t=W_0\exp\Big(\int_0^t\pi_r\,dR_r-\tfrac12\int_0^t\pi_r^2\,dr\Big),
 \qquad W_0>0,
\]
continuous at every date, including the endpoints of the schedule. No
integrability of \(\pi\) beyond the displayed one is imposed. Utility is
\(U(x)=x^{1-\gamma}/(1-\gamma)\).

The buyer's state is \(y_t=m_t\) on \(\mathcal A\) and
\(y_t=\E[m_t\mid\cH_t]\) off \(\mathcal A\), with conditional variance
\(u_t\) (\(u_t=0\) on \(\mathcal A\)). Off \(\mathcal A\),
\[
 dy=\kappa(\bar m-y)\,dt+(b+u_t)\,d\beta,\qquad
 \dot u=\sigma^2-2\kappa u-(b+u)^2,\qquad
 \beta=R-\int y\,dt,
\]
with \(u=0\) at each exit from \(\mathcal A\) and \(u=u_0\) at date \(0\)
if \(0\notin\mathcal A\) (this is \eqref{ld:eq:kalman}, applied on each
component of the complement conditionally on the information at its left
end). The variance stays nonnegative, because
\(\dot u=\sigma^2(1-\rho^2)\ge0\) at \(u=0\). On \(\mathcal A\),
\(dy=\kappa(\bar m-y)\,dt+b\,d\beta+c\,d\beta^\perp\) with \(\beta=B\),
\(c=\sigma\sqrt{1-\rho^2}\), and \(\beta^\perp\) a Brownian motion
independent of \(B\) (absent if \(\rho=\pm1\)). In both cases \(\beta\)
(and \(\beta^\perp\)) are \((\cH_t)\)-Brownian on the segment: at an
entry date the information added, \(m_s\), is independent of the later
increments of \((B,Z)\).

\subsubsection*{The candidate}
Let \(C\) solve \eqref{ld:eq:riccati} on its maximal interval
\([0,\theta^*)\). By Lemma~\ref{ld:lem:ko}, for \(\gamma>1\) one has
\(\theta^*=\infty\) and \(C\le0\), and for \(\gamma<1\), \(C\ge0\) is
increasing. Both facts also follow in two lines from the equation:
\(C'(0)=a\) has the sign of \(1-\gamma\), the equation is autonomous, so
\(C\) is monotone, and the leading coefficient
\(\sigma^2(1+a\rho^2)=\sigma^2(1-\rho^2+\rho^2/\gamma)\) of its right
side is positive, so that for \(a<0\) the right side has a negative root
at which the decreasing solution stops. Let \(T<\theta^*\), let
\(f^I(t,m)=A(t)+B(t)m+\tfrac12C(T-t)m^2\) be the informed solution of
Lemma~\ref{ld:lem:ko}, let \(\mathcal G_u\) be the Gaussian averaging of
Lemma~\ref{ld:lem:link}, defined for \(u\ge0\) with \(1-uC>0\), let
\(g(t;u)\) be given by \eqref{ld:eq:g}, and let
\(\Lambda(t)=\int_{[t,T]\setminus\mathcal A}g(s;u_s)\,ds\). As in
Theorem~\ref{ld:thm:add} define \(f^{\mathcal A}=f^I-(1-\gamma)\Lambda\)
on \(\mathcal A\) and
\(f^{\mathcal A}(t,y)=\mathcal G_{u_t}[f^I(t,\cdot)](y)-(1-\gamma)\Lambda(t)\)
off \(\mathcal A\).

\begin{lemma}[positivity propagates]\label{lv:lem:pos}
Let \(T<\theta^*\) and suppose \(1-u_0C(T)>0\) (needed only when
\(0\notin\mathcal A\)). Then \(1-u_tC(T-t)>0\) for all \(t\in[0,T]\). For
\(\gamma>1\) the hypothesis holds automatically.
\end{lemma}

\begin{proof}
For \(\gamma>1\), \(C\le0\) and \(u\ge0\). Let \(\gamma<1\), so \(a>0\),
\(C\ge0\), and put \(D(t)=1-u_tC(T-t)\) on a component of the complement
of \(\mathcal A\). A direct computation from the equations for \(u\) and
\(C\) gives
\begin{equation}\label{lv:eq:D}
 \dot D=-\sigma^2C\,D+C\,(b+u)^2+a\,u\,(1+bC)^2\ \ge\ -\sigma^2C\,D
\end{equation}
(the terms \(2\kappa uC\) cancel). Hence
\(D(t)\ge D(t_0)\exp\big(-\sigma^2\int_{t_0}^tC(T-r)\,dr\big)>0\), where
\(t_0\) is the left end of the component. There \(D(t_0)=1\) if it is an
exit from \(\mathcal A\) (\(u=0\)), and \(D(0)=1-u_0C(T)>0\) if
\(t_0=0\). On \(\mathcal A\), \(D=1\).
\end{proof}

\begin{lemma}[the candidate solves the system]\label{lv:lem:hjb}
Under the hypotheses of Lemma~\ref{lv:lem:pos}: on \(\mathcal A\),
\(f^{\mathcal A}_t+\mathcal L_{b,c}[f^{\mathcal A}]=0\); off
\(\mathcal A\),
\(f^{\mathcal A}_t+\mathcal L_{b+u_t,0}[f^{\mathcal A}]=0\);
\(f^{\mathcal A}(T,\cdot)=0\); \(f^{\mathcal A}\) is continuous at every
exit; and at every entry \(s\),
\begin{equation}\label{lv:eq:jump}
 \E\big[e^{f^{\mathcal A}(s,m_s)}\mid\cH_{s-}\big]
 =e^{f^{\mathcal A}(s-,\,y_{s-})}.
\end{equation}
\end{lemma}

\begin{proof}
On \(\mathcal A\), \(\Lambda\) is constant and the equation involves only
derivatives of \(f\). Off \(\mathcal A\) let \(u_t>0\),
\(\Psi=\mathcal G_{u_t}[f^I(t,\cdot)]\), \(f=f^I(t,\cdot)\), and let
\(\tE\) be expectation under the law of \(m\) with density proportional
to \(e^{f(m)}\) against \(N(y,u_t)\), which is Gaussian because
\(1-uC>0\) (Lemma~\ref{ld:lem:link}). Differentiation under the integral
and two integrations by parts give, as in the proof of
Proposition~\ref{ld:prop:gen}, \(\Psi_y=\tE f_m\),
\(\Psi_{yy}+\Psi_y^2=\tE[f_{mm}+f_m^2]\),
\(\Psi_t=\tE f_t+\frac12\dot u\,\tE[f_{mm}+f_m^2]\), and
\(\tE[(m-y)h]=u\,\tE[h'+hf_m]\). The last identity with \(h=1\) and
\(h=f_m\) yields \(y+(b+u)\Psi_y=\tE[m+bf_m]\) and
\(\tE[(m-y)f_m]=u\,\tE[f_{mm}+f_m^2]\). Substituting
\(f_t=-\mathcal L_{b,c}[f]\),
\begin{align*}
 \Psi_t+\mathcal L_{b+u,0}[\Psi]
 &=-\frac a2\,\tE(m+bf_m)^2
   +\frac a2\big(\tE[m+bf_m]\big)^2\\
 &\quad+\frac12\big(\dot u+(b+u)^2-\sigma^2+2\kappa u\big)
   \tE[f_{mm}+f_m^2].
\end{align*}
The second line vanishes by the variance equation. The first line is
\(-\frac a2\widetilde{\mathrm{Var}}\big((1+bC)m\big)
=-\frac a2(1+bC)^2u/(1-uC)=-(1-\gamma)g\), which cancels the contribution
\((1-\gamma)g\) of \(-(1-\gamma)\dot\Lambda\). Both sides are continuous
in \(u\ge0\) and in \(t\), and \(u_t\) vanishes either at isolated dates
or identically (when \(\rho^2=1\) and it starts at zero, in which case
the two operators coincide and \(g=0\)), so the equation holds
everywhere. The terminal condition and continuity at exits follow from
\(\mathcal G_0=\) identity. Finally, at an entry
\(m_s\mid\cH_{s-}\sim N(y_{s-},u_{s-})\), and \(\Lambda\) is continuous,
so \eqref{lv:eq:jump} is the definition of \(\mathcal G\).
\end{proof}

\subsubsection*{The theorem}

\begin{theorem}[verification]\label{lv:thm:ver}
Let \(T<\theta^*\) and, if \(0\notin\mathcal A\), \(1-u_0C(T)>0\) (no
condition for \(\gamma>1\)). Then for every \(t\in[0,T]\) and every
strategy,
\[
 \E\big[U(W_T)\mid\cH_t\big]\le
 \frac{W_t^{1-\gamma}}{1-\gamma}\,e^{f^{\mathcal A}(t,y_t)},
\]
with equality for \(\pi^*=(y+b_*f^{\mathcal A}_y)/\gamma\), where
\(b_*=b\) on \(\mathcal A\) and \(b_*=b+u_t\) off \(\mathcal A\).
Provided \(1-u_0C(T)>0\) (which is an additional condition only when
\(0\in\mathcal A\) and \(\gamma<1\)), the value before any observation is
\(W_0^{1-\gamma}e^{f^{\mathcal A}(0-,\hat m_0)}/(1-\gamma)\) with
\(f^{\mathcal A}(0-,\cdot)=\mathcal G_{u_0}[f^I(0,\cdot)]-(1-\gamma)\Lambda(0)\).
The optimal wealth process is unique, and \(\pi^*\) is unique up to
\(dt\otimes dP\)-null sets.
\end{theorem}

\begin{proof}
Write \(f=f^{\mathcal A}\) and \(c_*=c\) on \(\mathcal A\), \(c_*=0\) off
it. Define \(\zeta\) with \(\zeta_{0-}=1\) by
\[
 \frac{d\zeta}{\zeta}=-y\,d\beta+c_*f_y\,d\beta^\perp
\]
between entry dates, and by the multiplicative jump
\(J_s=\exp\{f(s,m_s)-f(s-,y_{s-})\}\) at each entry \(s\) (including
\(s=0\) if \(0\in\mathcal A\) and \(1-u_0C(T)>0\); if \(0\in\mathcal A\)
and \(1-u_0C(T)\le0\) the process is started at date \(0\) with
\(\zeta_0=1\) and only dates \(t\ge0\) are considered). By
\eqref{lv:eq:jump}, \(J_s>0\) and \(\E[J_s\mid\cH_{s-}]=1\).

\emph{Step 1 (supermartingale).} For any strategy, It\^o's formula gives
on each segment, with no drift,
\[
 d(\zeta W)/(\zeta W)=(\pi-y)\,d\beta+c_*f_y\,d\beta^\perp .
\]
So \(\zeta W\) is a nonnegative local martingale, hence a
supermartingale, on the segment. At an entry \(W\) does not move and is
\(\cH_{s-}\)-measurable, so
\[
 \E[\zeta_sW_s\mid\cH_{s-}]=\zeta_{s-}W_s\,\E[J_s\mid\cH_{s-}]
 =\zeta_{s-}W_{s-}.
\]
Chaining, \(\E[\zeta_TW_T\mid\cH_t]\le\zeta_tW_t\). No property of
\(\pi\) is used beyond \(\int_0^T\pi_t^2\,dt<\infty\).

\emph{Step 2 (identification).} The weight \(\pi^*\) is affine in \(y\)
with coefficients continuous on each segment, hence a strategy. Let
\(W^*\) be its wealth. It\^o's formula applied to
\(X=(W^*)^{-\gamma}e^{f(t,y)}\) on a segment, using
\(-\gamma\pi^*+b_*f_y=-y\), gives the drift
\[
 f_t+\mathcal L_{b_*,c_*}[f]=0
\]
(after the identity
\(-\gamma\pi^*y+\tfrac\gamma2(\pi^*)^2+\tfrac12y^2
=\tfrac a2(y+b_*f_y)^2+\tfrac{b_*^2}2f_y^2\)) and the diffusion of
\(\zeta\); at entries \(X\) jumps by \(J_s\). Hence
\(\zeta_T/\zeta_t=(W_T^*/W_t^*)^{-\gamma}e^{-f(t,y_t)}\), because
\(f(T,\cdot)=0\).

\emph{Step 3 (true martingale).} Put \(M=\zeta W^*/W_0\). It is the
product of the jumps \(J_s\) and, on each segment, of the stochastic
exponential
\[
 \Ex\Big(\int(\pi^*-y)\,d\beta+\int c_*f_y\,d\beta^\perp\Big).
\]
Both integrands are affine in \(y\) with coefficients bounded on
\([0,T]\) (Lemma~\ref{lv:lem:pos} and compactness give \(1-uC\) bounded
away from zero), so the integrand
\(\vartheta=(\vartheta_1,\vartheta_2)\) satisfies
\(|\vartheta_r|^2\le K_1+K_2y_r^2\) with constants \(K_1,K_2\). The
process \(y\) is Gaussian on \([0,T]\), being \(m\) on \(\mathcal A\) and
a linear filter of the Gaussian pair \((m,R)\) off it, and its means and
variances are bounded on \([0,T]\), say \(\mathrm{Var}\,y_r\le\bar v\).
Subdivide a segment into intervals \([t_i,t_{i+1}]\) of length at most
\(h\). By Jensen's inequality in time,
\[
 \E\,\exp\Big(\tfrac12\int_{t_i}^{t_{i+1}}|\vartheta_r|^2dr\Big)
 \le\frac1{t_{i+1}-t_i}\int_{t_i}^{t_{i+1}}
 \E\,\exp\Big(\tfrac h2\,(K_1+K_2y_r^2)\Big)\,dr<\infty
\]
as soon as \(hK_2\bar v<1\). The threshold for \(h\) is the same for
every interval; the value of the bound is not, and need not be. This is
the hypothesis of the partitioned form of Novikov's criterion
\citep[Corollary~3.5.14]{karatzasshreve1991}, applied on the segment with
the filtration \((\cH_t)\) started at its left end: the stochastic
exponential is a martingale on the segment, so its conditional mean
given the information at the left end is one. Together with
\(\E[J_s\mid\cH_{s-}]=1\) and the tower property, \(M\) is a martingale
on \([0,T]\).

\emph{Step 4 (duality).} For \(x,z>0\),
\(U(x)\le\tilde U(z)+zx\) with
\(\tilde U(z)=\frac{\gamma}{1-\gamma}z^{1-1/\gamma}\), with equality if
and only if \(x=z^{-1/\gamma}\); this holds for \(\gamma>1\) and for
\(0<\gamma<1\). Set \(Z=\zeta_T/\zeta_t\). By Steps 2 and 3,
\[
 \E\big[Z^{1-1/\gamma}\mid\cH_t\big]
 =e^{-f(t,y_t)(1-1/\gamma)}\,
  \E\big[(W^*_T/W^*_t)^{1-\gamma}\mid\cH_t\big]
 =e^{f(t,y_t)/\gamma},
\]
since \((W^*_T/W^*_t)^{1-\gamma}=e^{f(t,y_t)}M_T/M_t\). Take
\(z=\lambda Z\) with \(\lambda>0\) \(\cH_t\)-measurable, and use Step~1:
\[
 \E[U(W_T)\mid\cH_t]\le
 \frac{\gamma}{1-\gamma}\lambda^{1-1/\gamma}e^{f(t,y_t)/\gamma}
 +\lambda W_t .
\]
The choice \(\lambda=W_t^{-\gamma}e^{f(t,y_t)}\) gives the bound. For
\(W^*\),
\(\E[U(W^*_T)\mid\cH_t]=(W^*_t)^{1-\gamma}e^{f(t,y_t)}/(1-\gamma)\) by the
same identity. For \(t=0-\), when \(1-u_0C(T)>0\), the same lines apply
with \(\zeta_{0-}=1\).

\emph{Uniqueness.} A second optimiser \(W'\) makes Fenchel's inequality
an equality, so \(W'_T=W^*_T\). Then \(\zeta W'\) is a supermartingale
with the same initial expectation and terminal value as the martingale
\(\zeta W^*\), hence equals it, so \(W'=W^*\) by continuity and
\(\pi'=\pi^*\) almost everywhere.
\end{proof}

\begin{corollary}[the schedule theorem without a verification hypothesis]
\label{lv:cor:add}
Under the conditions of Theorem~\ref{lv:thm:ver} the value function of
the schedule \(\mathcal A\) is
\(W^{1-\gamma}e^{f^{\mathcal A}}/(1-\gamma)\): the last clause of
Assumption~\ref{ld:ass:wp} is a theorem, and its second clause follows
from \(1-u_0C(T)>0\). If \(1-u_0C(T)>0\), the certainty equivalents
before any observation satisfy \eqref{ld:eq:ce},
\[
 \mathrm{CE}^{\mathcal A}=\mathrm{CE}^{[0,T]}
 \exp\Big(-\int_{[0,T]\setminus\mathcal A}g(t;u_t)\,dt\Big),
\]
and the indifference fee \(\phi\) between \(\mathcal A\) at a fee
\(\phi W_0\) paid at date~\(0\) and \(\mathcal A'\) at no fee obeys
\(-\log(1-\phi)=\int_{[0,T]\setminus\mathcal A'}g(t;u'_t)\,dt
-\int_{[0,T]\setminus\mathcal A}g(t;u_t)\,dt\). For \(\gamma>1\) this
holds for every \(T\), every prior and every finite-interval schedule.
Theorem~\ref{ld:thm:add}, Corollary~\ref{ld:cor:date},
Propositions~\ref{ld:prop:bundle} and~\ref{ld:prop:lapse},
Theorem~\ref{ld:thm:sign} and Corollary~\ref{ld:cor:M} therefore hold
with Assumption~\ref{ld:ass:wp} replaced by the two inequalities
\(T<\theta^*\) and \(1-u_0C(T)>0\), which are void for \(\gamma>1\).
\end{corollary}

\begin{proof}
The first statement is Theorem~\ref{lv:thm:ver} with
Lemma~\ref{lv:lem:pos}. The certainty equivalent is
\(W_0\exp(f^{\mathcal A}(0-,\hat m_0)/(1-\gamma))\), and the factor
\(\mathcal G_{u_0}[f^I(0,\cdot)](\hat m_0)\) is common to all schedules.
The cited statements use Assumption~\ref{ld:ass:wp} only through the
value function of Theorem~\ref{ld:thm:add}.
\end{proof}

\begin{remark}[what the well-posedness assumption reduces to]
\label{lv:rem:wp}
The requirement \(1-u_tC(T-t)>0\) along the whole schedule follows from
its value at date~\(0\) (Lemma~\ref{lv:lem:pos}), and at date~\(0\) it
concerns the prior only. When \(0\in\mathcal A\) and
\(1-u_0C(T)\le0\) (possible only for \(\gamma<1\)), the conditional
problem after observing \(m_0\) is still solved by the theorem, but
\(\E\,e^{f^I(0,m_0)}=\infty\), so the value before observation is
infinite and no fee comparison before observation is made. What remains
of the assumption for \(\gamma<1\) is therefore a restriction on the
horizon and on the prior variance, not on the control problem.
\end{remark}

\subsection{The logarithmic constant on a finite state space}\label{lv:sec:K}

Let \(q_i>0\), \(i=1,\dots,n\), \(n\ge2\), \(\sum q_i=1\),
\(m=\min_iq_i\). For a probability vector \(P\) write \(\ell_i=P_i/q_i\),
\(\KL=\sum q_i\ell_i\log\ell_i\), \(\chi^2=\sum q_i(\ell_i-1)^2\), and let
\(L\) and \(K(q)\) be as before Theorem~\ref{ld:thm:log}. The function
\(L(x)=1-\sum_{k\ge1}x^k/(k(k+1))\) decreases strictly from \(1\) to
\(\log2\) on \((0,\frac12]\).

\begin{lemma}[two states]\label{lv:lem:two}
For \(n=2\), \(\KL\le L(m)\,\chi^2\), with equality for \(P\ne q\) only
if \(P\) excludes a state of probability \(m\).
\end{lemma}

\begin{proof}
Let \(q=(q_1,1-q_1)\), \(q_1\le\frac12\), \(P=(p,1-p)\),
\(J(p)=\KL(P\Vert q)\). The ratio is \(q_1(1-q_1)J(p)/(p-q_1)^2\), and
the derivative of \(J/(p-q_1)^2\) is \(F/(p-q_1)^3\) with
\(F=(p-q_1)J'-2J\). Here \(F(q_1)=F'(q_1)=0\) and
\(F''=(p-q_1)(2p-1)/(p^2(1-p)^2)\). On \((0,q_1)\), \(F''>0\), hence
\(F'<0\) and \(F>0\), and the ratio decreases, strictly, from its value
\(L(q_1)\) at \(p=0\). On \((q_1,1)\), \(F''\) is negative up to
\(\frac12\) and positive after it (and positive throughout when
\(q_1=\frac12\)), so \(F\) changes sign at most once, from negative to
positive: the ratio decreases and then increases, and stays strictly
below the larger of its limit \(\frac12\) at \(q_1\) and its value
\(L(1-q_1)\) at \(p=1\) inside the interval. Since
\(L(1-q_1)\le L(q_1)\) and \(L(q_1)\ge\log2>\frac12\), the claim
follows.
\end{proof}

\begin{theorem}[sharp constant for every finite state space]\label{lv:thm:K}
For every \(n\ge2\) and every \(P\),
\(\KL(P\Vert q)\le L(m)\,\chi^2(P\Vert q)\). Hence \(K(q)=L(q_{\min})\).
For \(P\ne q\) equality holds exactly when \(P=q(\cdot\mid\{i\}^c)\) for
a state with \(q_i=m\).
\end{theorem}

\begin{proof}
Put \(L=L(m)\) and \(F(P)=\KL-L\chi^2\). Since \(\sum q_i(\ell_i-1)=0\),
\begin{equation}\label{lv:eq:k}
 F(P)=\sum_iq_i\,k(\ell_i),\qquad
 k(t)=t\big(\log t-L(t-1)\big),\quad k(0)=0 .
\end{equation}
The function \(\log t-L(t-1)\) is strictly concave and vanishes at
\(t=1\) and, because \(L=-(1-m)\log(1-m)/m\), at \(t_1=1/(1-m)>1\).
Therefore
\begin{equation}\label{lv:eq:window}
 k(t)\le0\quad\text{for }t\in[0,1]\cup[t_1,\infty),\qquad
 k(t)>0\quad\text{for }t\in(1,t_1),
\end{equation}
and \(k\) vanishes only at \(0\), \(1\) and \(t_1\).

Let \(P\) maximise \(F\) over the simplex (compactness), let
\(S=\{i:\ell_i>0\}\) and \(N\) its complement. \(P\) is a local maximum
of \(F\) inside the face \(S\), so the first and second order conditions
hold there. First order: \(h(\ell_i)=\log\ell_i-2L\ell_i\) takes the
same value for all \(i\in S\). Second order:
\(\sum_{S}q_i(1/\ell_i-2L)\,d_i^2\le0\) whenever \(\sum_Sq_id_i=0\). If
two indices \(i,j\in S\) had \(\ell<1/(2L)\), then \(d_i=1/q_i\),
\(d_j=-1/q_j\) would violate this. So at most one index \(j\in S\) has
\(\ell_j<1/(2L)\). On \([1/(2L),\infty)\) the function \(h\) is strictly
decreasing, so all other indices of \(S\) share one value \(t\). Note
\(1/(2L)<1\) since \(L\ge\log2>\frac12\). Two cases.

\emph{Full support (\(N=\emptyset\)).} If no index is small, all
\(\ell_i=t\), so \(t=1\) and \(P=q\). Otherwise \(\ell_j=s<1/(2L)\) and
\(\ell_i=t\) for \(i\ne j\). Then \(\KL\) and \(\chi^2\) are those of the
two-state experiment with prior \((q_j,1-q_j)\), whose smallest
probability \(m'\) is at least \(m\). By Lemma~\ref{lv:lem:two} and
monotonicity of \(L\), \(\KL\le L(m')\chi^2\le L(m)\chi^2\).

\emph{Partial support (\(N\ne\emptyset\)).} Then \(q(N)\ge m\). If no
index is small, \(t=1/q(S)=1/(1-q(N))\ge t_1\). If the index \(j\) is
small, write \(w=q_j\ge m\), \(s=\ell_j\in(0,1)\),
\(A=S\setminus\{j\}\), \(r=q(A)\). \(A\) is not empty, for otherwise
\(s=1/w\ge1\). Now \(r\le1-w-m\) and
\[
 t=\frac{1-ws}{r}\ge\frac{1-ws}{1-w-m}>\frac1{1-m},
\]
because \((1-ws)(1-m)-(1-w-m)=w\,(1-s+sm)>0\). So in both subcases every
\(\ell_i\) lies in \([0,1]\cup[t_1,\infty)\), and \eqref{lv:eq:k},
\eqref{lv:eq:window} give \(F(P)\le0\). Since \(F(q)=0\), \(\max F=0\).

\emph{Equality.} Let \(F(P)=0\), \(P\ne q\); then \(P\) is a maximiser.
With full support, Lemma~\ref{lv:lem:two} would need \(P\) to vanish
somewhere, so this case is impossible. With partial support every term
\(k(\ell_i)\) must vanish, so \(\ell_i\in\{0,1,t_1\}\). A small index
has \(\ell_j\in(0,1)\), hence none exists, and
\(\ell_i=t=1/(1-q(N))\ge t_1\) on \(S\). So \(t=t_1\), \(q(N)=m\), and
\(N\) is a single state of least probability. Conversely such \(P\) has
\(\KL=-\log(1-m)\) and \(\chi^2=m/(1-m)\).
\end{proof}

\begin{corollary}\label{lv:cor:K}
In the public norm, \(V_{\mathrm{info}}\le\tau\,L(q_{\min})\,D\) for
every logarithmic buyer and every report with prior \(q\) on a finite
state space, where \(D=\E\,\chi^2(P_S\Vert q)\), and no smaller constant
is valid. Numerical result~\ref{ld:num:K} is thereby replaced by a
theorem, and parts~(i), (ii) and~(vi) of Theorem~\ref{ld:thm:log} hold
with \(K(q)=L(q_{\min})\) for every number of states.
\end{corollary}

\begin{proof}
Theorem~\ref{ld:thm:log}(i) and Theorem~\ref{lv:thm:K}.
\end{proof}

Put \(x_0=m/(1-m)\). Then \(\log(1+x_0)=L(m)\,x_0\), and because
\(x\mapsto\log(1+x)/x\) is strictly decreasing on \((0,\infty)\), for
every \(P\) with \(\chi^2(P\Vert q)\ge x_0\) the classical Jensen bound
\(\KL(P\Vert q)\le\log(1+\chi^2(P\Vert q))\)
\citep[Lemma~15]{makurzheng2020} implies
\(\KL(P\Vert q)\le L(m)\,\chi^2(P\Vert q)\) in one line. The nontrivial
content of Theorem~\ref{lv:thm:K} is therefore the regime
\(\chi^2(P\Vert q)<x_0\).

\subsection{The symmetric binary report}\label{lv:sec:bin}

\begin{proposition}\label{lv:prop:bin}
Let two states be equally likely, let the posteriors be
\(\frac12\pm d\), \(d\in(0,\frac12]\), so that
\(I(d)=\sum_{k\ge1}(2d)^{2k}/(2k(2k-1))\), and let \(\tau>0\). Then
\[
 \tau\big(1-e^{-I(d)}\big)\le2\tau d^2,
\]
with equality if and only if \(d=\frac12\).
\end{proposition}

\begin{proof}
Put \(y=4d^2\in(0,1]\). The claim is \(1-e^{-I}\le y/2\), that is
\[
 H(y)=I+\log(1-y/2)
 =\sum_{k\ge1}c_ky^k\le0,\qquad
 c_k=\frac{1}{2k(2k-1)}-\frac{1}{k\,2^k}.
\]
The series converges absolutely on \([0,1]\). The sign of \(c_k\) is
that of \(2^k-2(2k-1)\): \(c_1=0\), \(c_2,c_3<0\), and \(c_k>0\) for
\(k\ge4\), by induction: \(16>14\) at \(k=4\), and
\(2^k>2(2k-1)\) gives \(2^{k+1}>4(2k-1)=2(2k+1)+(4k-6)>2(2k+1)\). Also
\(H(1)=\log2+\log\frac12=0\), since \(I(\frac12)=\log2\). Hence, for
\(y\in(0,1)\),
\[
 H(y)=\sum_kc_k\,(y^k-y^4)+y^4H(1)=\sum_kc_k\,(y^k-y^4)<0,
\]
because each term is nonpositive (\(c_k\le0\) and \(y^k\ge y^4\) for
\(k<4\); \(c_k>0\) and \(y^k\le y^4\) for \(k\ge4\)) and the terms
\(k=2,3\) are negative.
\end{proof}

For \(\tau=0\) both sides vanish, and for a negative factor the
inequality would reverse; the tolerance of a logarithmic buyer is her
wealth and is positive. The inequality stated in
Example~\ref{lp:ex:binary} is thereby proved.

\subsection{Verification and scope}\label{lv:sec:scope}

The program distributed with this edition in the directory
\nolinkurl{verification/generators/v380_law1_verification} checks the
identity \eqref{lv:eq:D} and the lower bound of Lemma~\ref{lv:lem:pos}
on 600 random paths with \(\gamma<1\); all three coefficients of the
residual of the uninformed equation in Lemma~\ref{lv:lem:hjb}, including
the case \(u=0\) (largest residual \(6.3\times10^{-16}\)); by simulation
with fixed seeds, on four configurations that include a single-point
entry, the value of \(\pi^*\), the martingale property of \(M\), the dual
moment \(\E Z^{1-1/\gamma}\) and the loss from perturbing \(\pi^*\); the
inequality of Theorem~\ref{lv:thm:K} on random priors and posteriors and
on the families used in its proof; and Proposition~\ref{lv:prop:bin} at
50 digits. All checks pass. Simulation checks are statistical; the
others are floating-point or multiprecision computations without
interval certificates. The simulations cover one value of
\(\gamma<1\) and do not cover the regime \(0\in\mathcal A\),
\(1-u_0C(T)\le0\) of Remark~\ref{lv:rem:wp}.

Three limits of scope remain. The buyer consumes at \(T\) only, there is
one asset and one scalar forecast, and the schedule is a finite union of
intervals fixed in advance; a schedule chosen by the buyer as a stopping
rule is a different control problem and is not covered. The verification
argument is the standard martingale duality for power utility in a
Gaussian market, applied segment by segment with a jump of conditional
mean one at each entry; under full and partial information without
entries it is in \citet{kimomberg1996}, \citet{hondakamimura2011} and
\citet{colanerietal2021}, and no novelty is claimed for it beyond the
treatment of entries and the reduction of
Lemma~\ref{lv:lem:pos}. For the inequality \(\KL\le L(q_{\min})\chi^2\) on a finite state space,
a targeted literature search found the classical bound
\(\KL\le\log(1+\chi^2)\le\chi^2\) and \(f\)-divergence comparisons with
constant \(1\) \citep[Lemmas~15 and~18]{makurzheng2020}, minimal-mass
reverse Pinsker inequalities expressed through total variation or
likelihood-ratio bounds \citep[Theorem~28]{sasonverdu2016}
\citep{binette2019}, sharp relative-entropy bounds under ordered
\(\chi^2\) constraints \citep{sason2026}, and the distinct two-point
logarithmic Sobolev constant \((1-2p)/\log((1-p)/p)\) for entropy against
a Dirichlet form \citep{diaconissaloffcoste1996}; the sharp constant
\(L(q_{\min})=-(1-q_{\min})\log(1-q_{\min})/q_{\min}\) for
\(\KL\le L(q_{\min})\chi^2\) was not found in that search.
\par\endgroup

\chapter{Law II. The noise floor}\label{sec:mu}

Even at zero acquisition cost, a moving fundamental supplies fresh
uncertainty. The rate at which orders can remove it depends on how
strongly traders respond to their forecasts and on when they commit
capital.

\section{Public observations and uncertainty}

\paragraph{Definition (two observation channels).}
Let \(\mu_t\in\mathbb R^d\) and observe the record \(D\) and flow \(Q\)
given by
\[
 d\mu_t=-A\mu_t\,dt+\Sigma^{1/2}dW_t,\qquad
 dD_t=\sqrt\rho\,\mu_t\,dt+dB_t,\qquad
 dQ_t=x_t\,dt+\sigma_z\,dB_t^z .
\]
The Brownian motions are independent, with identity covariance in
their respective dimensions, and independent of the initial state.
Assume \(\Sigma\succ0\), \(-A\) stable, \(\rho\ge0\), \(\sigma_z>0\),
finite initial second moment and finite initial differential entropy.
The adapted flow has uniformly bounded second moment. Let
\(\mathcal F_t\) be the observation history. Public prices are measurable
functions of that history. Write \(\hat z_t=\mathbb E[z_t\mid\mathcal F_t]\),
\(\delta_t=\hat\mu_t-\mu_t\), and \(U_t=\mathbb E[|\delta_t|^2\mid
\mathcal F_t]\). Define
\[
 \begin{gathered}
 \langle Z\rangle_H=H^{-1}\int_0^H\mathbb E Z_t\,dt,\quad
 V_H=\langle U\rangle_H,\\
 J_H=\sigma_z^{-2}\langle|x-\hat x|^2\rangle_H,\quad
 a=\operatorname{tr}A,\quad s=\operatorname{tr}\Sigma^{1/2}.
 \end{gathered}
\]
Thus \(J_H\) measures the power in the unpredictable part of orders
in units of noise variance. Any price estimate \(p_t\) has mean squared
error \(\mathbb E U_t+\mathbb E|p_t-\hat\mu_t|^2\) by projection.

\paragraph{Assumption (filter regularity).}
Use a posterior density \(\pi_t\) satisfying the innovations equation
with drift \(\mathcal L^*\pi_t\), the forward operator of the state,
and observation coefficients
\[
 \pi_t(y)\sqrt\rho\,(y-\hat\mu_t),\qquad
 \pi_t(y)\big(\mathbb E[x_t\mid\mu_t=y,\mathcal F_t]-\hat x_t\big)/\sigma_z .
\]
Assume the entropy Itô formula, integration by parts with vanishing
boundary terms and expectation of the stochastic integrals with mean
zero are justified, with finite endpoint entropies. These conditions
allow a history-dependent strategy. They exclude an extra public
signal about the state outside the observation equations.
For a scalar state, an initial law $\Gamma_0*N(0,v_0)$ with $v_0>0$ and
$\Gamma_0$ of Gaussian tails, and the linear rule
$x_t=\mathsf T_t(\mu_t-p_t)$ whose loading and price are functionals of
the public history with $\mathsf T$ bounded and $p$ continuous, the
assumption is a theorem on every finite horizon
(Theorem~\ref{lf:T:exp} and Corollary~\ref{lf:C:bdd} in
Appendix~\ref{app:filter_reg}); for an unbounded loading it holds under
the integrability condition \eqref{lf:eq:E}. Constant loadings,
including states with compound Poisson jumps, are treated in
Section~\ref{sec:filter-regularity}.

\paragraph{Lemma (finite-horizon uncertainty relation).}
For \(h_t=-\mathbb E\int\pi_t\log\pi_t\) one has
\begin{equation}\label{eq:lawtwo-entropy}
 s^2\le V_H\left(2a+\rho V_H+J_H+
                     \frac{2(h_H-h_0)}{H}\right).
\end{equation}
Moreover \(\sup_{H>0}h_H<\infty\).

\paragraph{Proof.}
Put \(b_t=\nabla\log\pi_t(\mu_t)\) and
\(I_t=\mathbb E[b_t^\top\Sigma b_t]\).
The drift contribution to entropy is the divergence \(-a\) of the
state drift plus \(I_t/2\) from diffusion. The second derivative
of \(-z\log z\) is \(-1/z\), so the observation terms give, in the
integrated form in which the entropy It\^o formula is assumed,
\[
 2(h_H-h_0)=\int_0^H\Big(-2a+I_t-\rho\mathbb E U_t-
 \sigma_z^{-2}\mathbb E\big|
 \mathbb E[x_t\mid\mu_t,\mathcal F_t]-\hat x_t\big|^2\Big)dt .
\]
Conditional projection bounds the last squared norm in expectation by
\(\mathbb E|x_t-\hat x_t|^2\). Integration by parts gives
\(\mathbb E[\delta_t b_t^\top\mid\mathcal F_t]=I_d\).
Hence \(s=\mathbb E[\delta_t^\top\Sigma^{1/2}b_t]\).
Cauchy--Schwarz over time and states gives
\(s^2\le V_H H^{-1}\int_0^H I_t\,dt\). Substitute the entropy
identity. Stability bounds \(\sup_t\mathbb E|\mu_t|^2\) by the
state convolution formula. Removing conditioning and maximizing
entropy at fixed second moment gives
\(h_t\le(d/2)\log(2\pi e\,\mathbb E|\mu_t|^2/d)\).

\paragraph{Remark (filtering identity).}
The information balance follows the Gaussian channel results of \citet{duncan1970} and \citet{kadotazakaiziv1971}, and the filtering identities
of \citet{mayerwolfzakai1984}, \citet[equations~(20) and~(36)]{mitternewton2005} and \citet{goughamini2017}. The score pairing used below is a conditional
form of the Bayesian information inequality of \citet{vantrees1968}.
Lower bounds for nonlinear filtering built on it
\citep{bobrovskyzakai1976,galdos1979,bobrovskymayerwolfzakai1987}
require a differentiable state-dependent drift; the entropy balance here
does not, so the informed flow may be any adapted strategy. For a scalar
Ornstein--Uhlenbeck state the long-run relation holds without the
filter-regularity assumption, for every order rate that is a causal
functional of the state, of private signals and of the public record
(Theorem~\ref{ca:thm:ent}). The trace constant comes
from the score pairing. It cannot be raised to
\(d\operatorname{tr}\Sigma\), which exceeds \(s^2\) whenever the
diffusion eigenvalues \(\lambda_i\) differ. For \(A=\nu I_d\), diagonal
\(\Sigma\) and coordinatewise unit response, the stationary variance is
\(\sum_i w(\kappa,\nu,\lambda_i)\), which is asymptotic to
\(s/\sqrt\kappa\) as \(\kappa\to\infty\). The raised constant would
require at least \(\sqrt{d\operatorname{tr}\Sigma/\kappa}\) to leading
order, which this example violates.

\section{From orders to capacity}\label{sec:mu-bridge}

\paragraph{Assumptions (B1 and B2).}
Let \(T_t^I\ge0\) be public aggregate tolerance. The strategy restriction
and the capacity restriction are, respectively,
\begin{align}
 \mathbb E[|x_t-\hat x_t|^2\mid\mathcal F_t]
   &\le (T_t^I)^2 U_t ,\tag{B1}\\
 \mathbb E[(T_t^I)^2|\delta_t|^2]
   &\le\bar Q\,\mathbb E|\delta_t|^2 .\tag{B2}
\end{align}
Take a common finite \(\bar Q\) for almost every date. A sure cap
\(T_t^I\le\bar T\) permits \(\bar Q=\bar T^2\). Nonpositive covariance
of \((T_t^I)^2\) with \(|\delta_t|^2\) permits
\(\bar Q=\sup_t\mathbb E[(T_t^I)^2]\) when finite. In a stationary
population this latter expression reduces to \(\mathbb E[(T^I)^2]\)
under the covariance condition.

\paragraph{Lemma (flow bound).}
Let \(\mathcal G_t^u\supseteq\mathcal F_t\) and let
\(x_t=x_t^0+\sum_u\varphi_{u,t}(\mathbb E[\mu_t\mid\mathcal G_t^u]-g_t)\),
where \(x_t^0,g_t\) and the maps are public, and the maps have public
Lipschitz constants \(\tau_u(t)\) summing to \(T_t^I\).
Then (B1) holds. Under (B1) and (B2),
\begin{equation}\label{eq:lawtwo-flow}
 J_H\le \sigma_z^{-2}\langle(T^I)^2|\delta|^2\rangle_H
 \le \bar Q V_H/\sigma_z^2 .
\end{equation}
\paragraph{Proof.}
Replace each private forecast by \(\hat\mu_t\) to obtain a public
predictor of \(x_t\). Its conditional root mean squared error is at
most \(\sum_u\tau_u(t)\sqrt{U_t}\) by the triangle inequality and
conditional Jensen. The conditional mean does at least as well.
Take expectations, use public measurability of tolerance, and integrate
(B2). The linear choice \(\varphi_{u,t}(y)=\tau_u(t)y\) with \(g_t=p_t\)
is price-taking quadratic demand.

\paragraph{Remark (weighting by error).}
Consider equally probable regimes with tolerance \(1,3\) and absolute
error \(1,2\), respectively. Independent symmetric signs preserve zero
conditional mean. Then
\[
 \mathbb E[(T^I)^2|\delta|^2]=18.5,\qquad
 \mathbb E[(T^I)^2]\mathbb E|\delta|^2=12.5 .
\]
The smallest capacity coefficient is \(18.5/2.5=7.4\), and the sure
bound \(9\) suffices. This calculation concerns the substitution in
the flow estimate alone.

\section{The master law}

\paragraph{Theorem MU (flow clearing).}
Under the observation and regularity assumptions and (B1)--(B2), put
\[
 \kappa=\rho+\bar Q/\sigma_z^2,\qquad
 w(\kappa,a,s^2)=\frac{s^2}{a+\sqrt{a^2+\kappa s^2}} .
\]
Suppose also that the datewise hypotheses of Theorem M hold with
\(m_t=p_t-\mu_t\) and positive public \(T_t^I\). Then
\begin{equation}\label{eq:lawtwo-master}
 \liminf_{H\to\infty} V_H\ge
 \max\left\{2\liminf_{H\to\infty}\langle C/T^I\rangle_H,\,
              w(\kappa,a,s^2)\right\}.
\end{equation}
The noise term holds without participation. For stationary joint laws
the left side is \(\bar V=\mathbb E|\delta_t|^2\) and the cost term is
\(2\mathbb E[C_t/T_t^I]\). For bundled participation on each horizon
and a sure cap \(\bar T>0\), the cost term may instead be
\(2\liminf_H\langle C\rangle_H/\bar T\).

\paragraph{Proof.}
Apply Theorem M at each date, divide by the public tolerance and take
expectations. For bundles use \eqref{eq:lawone-bundle} before bounding
tolerance. Choose \(H_k\to\infty\) such that
\(V_{H_k}\to v=\liminf_H V_H\). If \(v=\infty\) the noise term of
\eqref{eq:lawtwo-master} holds trivially, so let \(v<\infty\). At these
very horizons substitute
\eqref{eq:lawtwo-flow} in \eqref{eq:lawtwo-entropy} to obtain
\[
 s^2\le V_{H_k}
 \left(2a+\kappa V_{H_k}+\frac{2(h_{H_k}-h_0)}{H_k}\right)
 \le V_{H_k}\left(2a+\kappa V_{H_k}+\frac{2K}{H_k}\right),
\]
where \(K=\sup_{t\ge0}h_t-h_0<\infty\). The upper endpoint allowance
vanishes because \(V_{H_k}\) is bounded. Hence
\(2av+\kappa v^2\ge s^2\). Its nonnegative threshold is \(w\),
including \(s^2/(2a)\) when \(\kappa=0\). The cost comparison on
\(H_k\) dominates the global lower limit of the cost averages.

\paragraph{Remark (upper limits).}
Without either trading restriction, taking upper limits directly in
\eqref{eq:lawtwo-entropy} gives
\(M_{\rm lev}(2a+\rho M_{\rm lev}+M_{\rm flow})\ge s^2\),
where \(M_{\rm lev}=\limsup_H V_H\) and
\(M_{\rm flow}=\limsup_H J_H\). These two upper limits need not be
attained together. The finite-horizon comparison supplies the lower
limit in Theorem MU.

\section{Stationary linear benchmarks}

\paragraph{Proposition (Kalman--Bucy variance).}
Let \(d=1\), \(A=\nu>0\), \(\Sigma=\sigma^2>0\), with Gaussian initial
law. For fixed \(T>0\) and \(x_t=cT(\mu_t-\hat\mu_t)\), \(c>0\), the
stationary posterior variance is
\[
 V_c=w(\rho+c^2T^2/\sigma_z^2,\nu,\sigma^2).
\]
For \(c=1\) the noise term with \(\bar Q=T^2\) is attained. For \(c>1\)
adaptedness and finite power still hold but (B1) fails.

\paragraph{Proof.}
Adding the known drift \(cT\hat\mu_t\,dt\) to observed flow leaves
innovations unchanged. The classical Kalman--Bucy \citeyearpar{kalmanbucy1961} covariance
equation is
\(\dot V=\sigma^2-2\nu V-(\rho+c^2T^2/\sigma_z^2)V^2\).
Its unique positive stationary root attracts all nonnegative initial
variances. Conditional order variance is \(c^2T^2V\), giving the
claimed ratio and a strictly smaller root for \(c>1\).

For unit response the expansion is
\(V_1=\sigma\sigma_z/T-\nu\sigma_z^2/T^2+O(T^{-3})\).
In particular \(TV_1/2<\sigma\sigma_z/2\), an upper limit on the
flow cost financeable at this variance.

\paragraph{Proposition (stock clearing).}
Replace flow by observation of \(S_t=T\mu_t-z_t\) with
\(dz_t=-\theta z_t\,dt+\sigma_z\,dB_t^z\), \(\theta>0\), and jointly
Gaussian initial states. Put \(D_*=T^2\sigma^2+\sigma_z^2\).
The stationary variance is \(w(\kappa_*,a_*,s_*^2)\), where
\[
 \kappa_*=\rho+\frac{T^2(\theta-\nu)^2}{D_*},\qquad
 a_*=\nu+\frac{(\theta-\nu)T^2\sigma^2}{D_*},\qquad
 s_*^2=\frac{\sigma^2\sigma_z^2}{D_*}.
\]
\paragraph{Proof.}
The observable \(dS_t+\theta S_tdt\) has loading \(T(\theta-\nu)\),
noise variance rate \(D_*\), and covariation rate \(T\sigma^2\) with
the state. Projecting the state noise onto this observation noise
gives the correlated-noise Riccati equation
\[
 \dot V=\sigma^2-2\nu V-\rho V^2-
             \frac{(T(\theta-\nu)V+T\sigma^2)^2}{D_*}.
\]
Expansion gives the stated coefficients. As \(T\to\infty\),
\(a_*\to\theta\), \(\kappa_*\) stays bounded and
\(V\sim\sigma_z^2/(2\theta T^2)\).

The static inverse-square dependence also appears in \citet{grossmanstiglitz1980} and \citet[working paper equation~(12)]{garleanupedersen2018}. The continuous stock calculation uses the shared
state noise in \(dS_t\).

\section{Pro-cyclical entry}

\paragraph{Definition (entry rule).}
Let \(T_t^I=g(U_t)\) for a nondecreasing nonnegative function \(g\).
Then \(\mathbb E[(T_t^I)^2|\delta_t|^2]=\mathbb E[g(U_t)^2U_t]\).
For an independent copy \(U'\) of \(U=U_t\),
\[
 2\operatorname{Cov}(g(U)^2,U)=
 \mathbb E[(g(U)^2-g(U')^2)(U-U')].
\]
The integrand is nonnegative and has positive expectation whenever
\(g(U)\) varies with positive probability and the moments exist.
Entry based on realized private error would require an independent
justification of the first inequality in \eqref{eq:lawtwo-flow}.

\paragraph{Lemma (dispersion and moment bounds).}
Let \(X=(T_t^I)^2,\ Y=|\delta_t|^2\) have positive finite means and
finite variances. Suppose uniformly in time that their coefficients
of variation are bounded by \(k_T,k_\delta\), and that their correlation
is at most \(r_+\) whenever defined. Then (B2) holds with
\[
 \bar Q=(1+\max\{r_+,0\}k_Tk_\delta)\sup_t\mathbb E[(T_t^I)^2]
\]
when finite. Alternatively for conjugate \(r,r'>1\) and \(\eta>0\),
\[
 \mathbb E[XY]\le \eta^r\mathbb E[X^r]/r+
                         \eta^{-r'}\mathbb E[Y^{r'}]/r'.
\]
\paragraph{Proof.}
Expand the covariance and bound each standard deviation by the mean
times its coefficient of variation. A constant factor has zero
covariance. The second bound is Young's inequality for
\(\eta X,Y/\eta\). It supplies a capacity coefficient if its ratio to
\(\mathbb E Y\) is uniformly bounded.

\paragraph{Theorem (power-law entry).}
Keep the observation assumptions and (B1). Let \(T_t^I=cU_t^p\),
\(c>0,\ p\ge0\), with constant entry for \(p=0\). Assume along a
minimizing sequence for \(V_H\) that
\[
 \limsup_{k\to\infty}
 \frac{\langle U^{2p+1}\rangle_{H_k}}{V_{H_k}^{2p+1}}
 \le\Lambda_p<\infty .
\]
In stationarity this is the single moment ratio
\(\mathbb E U^{2p+1}/(\mathbb E U)^{2p+1}\).
Then \(v=\liminf_H V_H\) is at least the unique positive root \(v_p\)
of
\[
 \frac{c^2\Lambda_p}{\sigma_z^2}v_p^{2p+2}
        +\rho v_p^2+2av_p=s^2 .
\]
At fixed \(p,\Lambda_p,a,\rho,s\), as \(c/\sigma_z\to\infty\),
\[
 v_p\sim\left(\frac{s\sigma_z}{c\sqrt{\Lambda_p}}\right)^{1/(p+1)} .
\]
\paragraph{Proof.}
On \(H_k\) the flow bound gives
\(J_{H_k}\le(c^2/\sigma_z^2)(\Lambda_p+o(1))V_{H_k}^{2p+1}\).
Insert this into the entropy inequality with the same upper endpoint
allowance \(2K/H_k\). The resulting limiting polynomial at \(v\)
is at least \(s^2\). It increases strictly from zero to infinity.
The root tends to zero, so its linear and quadratic terms vanish
relative to \(s^2\), giving the equivalent.

\paragraph{Remark (variation across dates and states).}
The moment ratio \(\Lambda_p\) is a property of the equilibrium path.
The primitives do not determine it, so the theorem is a bound
conditional on \(\Lambda_p\), and the asymptotic rate requires
\(\Lambda_p\) to stay bounded as \(c/\sigma_z\) grows.
The exponents for \(p=0,1/2,1\) are \(1,2/3,1/2\).
Jensen's inequality gives a lower bound on the moment ratio.
An upper bound at each date alone leaves the variation of
\(\mathbb E U_t\) across dates uncontrolled. Even in stationarity, if
\(U=M\) with probability \(\varepsilon\) and zero otherwise, then for
\(p>0\)
\[
 \frac{\mathbb E[g(U)^2U]}{\mathbb E[g(U)^2]\mathbb E U}
 =\varepsilon^{-1},\qquad
 \frac{\mathbb E U^{2p+1}}{(\mathbb E U)^{2p+1}}=\varepsilon^{-2p}.
\]
Both effects persist at fixed mean by setting \(M=\mathbb E U/\varepsilon\).

\paragraph{Corollary (saturation).}
For \(g(u)=T_{\max}u/(u+u_0)\), \(T_{\max},u_0>0\), the noise floor is
at least \(w(\rho+T_{\max}^2/\sigma_z^2,a,s^2)\). With the third-moment
ratio \(\Lambda_1\) above it is also at least the positive root of
\[
 \frac{T_{\max}^2\Lambda_1}{u_0^2\sigma_z^2}v^4+\rho v^2+2av=s^2.
\]
\paragraph{Proof.}
Use \(g(u)^2u\le T_{\max}^2\min\{u,u^3/u_0^2\}\) and apply each
estimate separately on the same horizons. The first estimate also
holds uniformly for \(T_{\max}u^p/(u^p+u_0^p)\), \(p>0\), including
its pointwise limit, which takes value \(T_{\max}/2\) at \(u_0\).

\section{Matrix shape and discrete innovations}

\paragraph{Proposition (attainability with finitely many channels).}
For a stationary linear Gaussian filter augment the public record
by \(N\) independent unit-noise measurements of loading matrix \(H\).
For a trace budget \(D>0\), define
\[
 L_\rho(P)=\Sigma-AP-PA^\top-\rho P^2,\qquad
 \psi_\rho(D)=
 \min_{\substack{P\succ0,\ \operatorname{tr}P\le D\\L_\rho(P)\succeq0}}
 \operatorname{tr}(\Sigma P^{-1}).
\]
Put \(B_*=\Sigma^{-1/2}A+A^\top\Sigma^{-1/2}\),
\(b=\lambda_{\max}(B_*)\), and \(r=D/s\).
Then
\[
 \psi_\rho(D)\ge s^2/D,\qquad
 \psi_\rho(D)=s^2/D
 \quad\Longleftrightarrow\quad
 D\le D_c=\frac{2s}{b+\sqrt{b^2+4\rho}} .
\]
Attainment of this equality by \(N\) measurements additionally requires
and suffices, given \(D\le D_c\), that
\(\operatorname{rank}((1-\rho r^2)I_d-rB_*)\le N\).

\paragraph{Proof.}
A sufficiently small positive scalar matrix is feasible. The Schur
complement represents feasibility by
\[
 \begin{pmatrix}
 \Sigma-AP-PA^\top & \sqrt\rho P\\
 \sqrt\rho P & I_d
 \end{pmatrix}\succeq0 .
\]
The trace cap bounds the feasible set and the objective diverges at
singular matrices. Strict convexity of the inverse trace objective
for positive definite \(\Sigma\) gives uniqueness. Matrix
Cauchy--Schwarz gives
\(s^2\le\operatorname{tr}P\,\operatorname{tr}(\Sigma P^{-1})\),
with equality at full budget only for \(P=r\Sigma^{1/2}\).
Congruence of \(L_\rho(P)\) by \(\Sigma^{-1/2}\) then gives
\((1-\rho r^2)I_d-rB_*\). Since
\(\operatorname{tr}(\Sigma^{1/2}B_*)=2a>0\), \(b>0\).
Solving \(1-\rho r^2-rb\ge0\) gives the threshold. The Riccati
equation requires \(L_\rho(P)=PH^\top HP\). Factorization of
\(P^{-1}L_\rho(P)P^{-1}\) gives precisely the rank test. Below
the threshold all \(d\) directions are required.

\paragraph{Lemma (sharp one-step entropy constant).}
Let \(w\) have a density, finite second moment and finite differential
entropy. For every independent \(X\) with the same regularity and
positive definite covariance,
\[
 h(X+w)-h(X)\ge\frac d2\log\left(
 1+\frac{N_w}{(\det\operatorname{Cov}X)^{1/d}}\right),\qquad
 N_w=\frac{e^{2h(w)/d}}{2\pi e}.
\]
The largest constant valid for all such \(X\) is \(N_w\).
\paragraph{Proof.}
The Shannon--Stam entropy-power inequality \citep{shannon1948,stam1959} gives
\(N_{X+w}\ge N_X+N_w\), and Gaussian maximal entropy gives
\(N_X\le(\det\operatorname{Cov}X)^{1/d}\). For sharpness take
\(X=\sqrt\epsilon Z\) with standard Gaussian \(Z\). A candidate
constant \(c\) must satisfy \(N_{w+\sqrt\epsilon Z}\ge\epsilon+c\).
Gaussian smoothing increases entropy and upper semicontinuity under
second-moment convergence bounds its upper limit by \(h(w)\).
Thus \(c\le N_w\). In one dimension a non-Gaussian shock has
\(N_w<\operatorname{Var}w\).

\paragraph{Proposition (discrete Kalman and Fisher bounds).}
Let \(\mu_{k+1}=F\mu_k+w_k\) and \(Y_k=H\mu_k+\epsilon_k\)
with independent initial state, independent identically distributed
innovations \(w_k\) and independent standard Gaussian measurement
errors. Assume finite positive definite covariances, positive smooth
state-prior and innovation densities, finite positive definite Fisher
matrices and the integration by parts conditions for the Bayesian
information inequality. Write \(J(Z)\) for location Fisher information,
\(\Omega=H^\top H\), and define
\[
 P_0=L,\qquad V_k=(P_k^{-1}+\Omega)^{-1},\qquad
 P_{k+1}=FV_kF^\top+Q .
\]
Denote this posterior recursion by \(V_k(L,Q)\). Then
\[
\begin{aligned}
 V_k(J(\mu_0)^{-1},J(w)^{-1})
 &\preceq\mathbb E\operatorname{Cov}(\mu_k\mid Y_{0:k})\\
 &\preceq V_k(\operatorname{Cov}\mu_0,\operatorname{Cov}w).
\end{aligned}
\]
\paragraph{Proof.}
The linear least-squares estimator has the upper covariance by
successive orthogonal projections. For the lower bound apply the
Bayesian information inequality to the state trajectory. Each
measurement adds \(\Omega\) to its diagonal information block.
With \(J=J(w)\), a transition adds the block
\(\left(\begin{smallmatrix}F^\top JF&-F^\top J\\-JF&J\end{smallmatrix}\right)\)
by independence of the scores. Eliminating a current block of
posterior information \(V^{-1}\) leaves prediction information
\[
 J-JF(V^{-1}+F^\top JF)^{-1}F^\top J
 =(J^{-1}+FVF^\top)^{-1}.
\]
Starting from the prior information \(J(\mu_0)\) and including the
date-zero observation yields the claimed last inverse block. For
Gaussian priors and shocks both recursions coincide.

The lower recursion is the linear-state case of the recursive posterior
Cram\'er--Rao bound of \citet{bobrovskyzakai1975} and
\citet[Proposition~1]{tichavskymuravchiknehorai1998}, built on the
inequality of \citet{vantrees1968}. It is
recorded here in the notation of the continuous-time comparison and is
not a new bound.

\chapter{Law III. The strategic law and disclosure reversal}\label{sec:strategic}

How much can a faster exchange learn if it changes who buys information?
A second informed trader competes away the first trader's incentive to
delay revelation. Yet faster auctions also reduce the second trader's
return to research. The interval of costs that supports one insider
therefore determines when a change in trading speed can leave substantial
price error. Taking research costs and auction intervals to zero in
different orders selects different markets. A public report changes the
same participation decision by reducing the variance left to trade on.
The largest resulting increase in terminal forecast error measures how
much information a disclosure policy can displace through entry.

\section{The one-lot economy}\label{sec:law3-model}

\paragraph{Definition (lot, clock, insiders).}
A \emph{lot} is one fact \(v\sim\mathcal N(0,\Sigma_0)\) that is
announced at a random time \(L\sim\mathrm{Exp}(\nu)\) independent of
\(v\). Trading takes place in batch auctions at times
\(\Delta,2\Delta,\dots\); auction \(t\) takes place with probability
\(q^t\), where
\[
 q=e^{-\nu\Delta}\in(0,1),\qquad D:=\nu\Delta .
\]
Noise traders submit independent Gaussian orders of volatility
\(\sigma\) per unit time, so that the noise in one auction has variance
\(\sigma^2\Delta\). A competitive Bayesian market maker sets the price
equal to the conditional expectation of \(v\) given the history of
aggregate order flow. There are \(n\ge0\) insiders, each of whom knows
\(v\) exactly. Write \(p_t\) for the price after auction \(t\) and
\(\Sigma_t=\mathbb E[(v-p_t)^2]\).

\paragraph{Definition (entry).}
There is a pool of \(N\ge1\) identical potential insiders. Each may pay
a cost \(k>0\) at the birth of the lot to learn \(v\); when the cost
arises from a research flow \(c\) over the life of the lot,
\(k=c\,\mathbb E L=c/\nu\). Entry is decided once, at birth, and there
is no timing option. Entry is \emph{observable} if the realized count
\(n\) is public before the first auction, and \emph{hidden} if the
market maker does not observe it.

\paragraph{Assumption A (scope of the equilibrium analysis).}
(A1) The value is Gaussian and the lifetime is exponential.
(A2) All insiders hold the same information.
(A3) Entry takes place at birth and, unless stated otherwise, is
observable.
(A4) We seek symmetric, translation-invariant linear Markov equilibria
\(x_{i,t}=\beta_t(v-p_{t-1})\) with deterministic, possibly time-dependent
coefficients. In particular there is no separate order proportional to
the price level. Insiders maximize expected trading gains, taking the
pricing rule and rival strategies as given. Orders are chosen before
the current independent noise draw. Admissible deviations are adapted,
square integrable at each finite date and have absolutely summable
survival-weighted expected absolute gains. Equilibrium continuation
values are finite at every state. Symmetry and the absence of a
price-level term are restrictions of convenience only:
Theorem~\ref{thm:law3-affine} shows that every affine Markov equilibrium
has both properties.

\paragraph{Definition (root function and primitives).}
For an integer \(n\ge1\) put
\[
 g_n(r):=\frac{(n+1)r-1}{r^{3/2}\bigl(1+(n-1)r\bigr)},\qquad
 r\in\Bigl(\tfrac1{n+1},1\Bigr],
\]
and let \(r_n^*(q)\) denote a root of the \emph{root equation}
\begin{equation}\label{eq:law3-root}
 (n+1)r-1=q\,r^{3/2}\bigl(1+(n-1)r\bigr),\qquad\text{that is,}\quad g_n(r)=q .
\end{equation}
Define
\[
 \Theta(r,q):=\frac{q\sqrt{r(1-r)}}{1-q\sqrt r},\qquad
 \mathrm{Agg}_n(\Delta):=\sigma\sqrt{\Sigma_0\Delta}\;\Theta\bigl(r_n^*(q),q\bigr),\qquad
 \pi_n(\Delta):=\frac{\mathrm{Agg}_n(\Delta)}{n},
\]
the \emph{normalized lifetime-weighted price error}
\[
 f_n(q):=(1-q)\sum_{t\ge0}q^t\bigl(r_n^*(q)\bigr)^t=\frac{1-q}{1-q\,r_n^*(q)},\qquad f_0(q):=1,
\]
and the fast-trading constants
\[
 G_{\max}:=\sigma\sqrt{\frac{\Sigma_0}{2\nu}},\qquad z:=\frac{k}{G_{\max}} .
\]
Starting the time index of \(f_n\) at \(t=1\) multiplies \(f_n\) by
\(r_n^*\) and changes no limit as \(\Delta\downarrow0\).

\paragraph{Theorem U (equilibrium of one lot).}
Under Assumption A with \(n\ge1\) insiders, equation
\eqref{eq:law3-root} has exactly one root
\(r_n^*(q)\in(\tfrac1{n+1},1)\), and the only equilibrium in this symmetric linear
Markov class has
\[
 \Sigma_t=\Sigma_0\,\bigl(r_n^*(q)\bigr)^t,\qquad t=0,1,2,\dots,
\]
aggregate expected insider profit \(\mathrm{Agg}_n(\Delta)\) and
per-insider expected profit \(\pi_n(\Delta)\). In the monopoly case
\(n=1\), with \(r=r_1^*(q)\in(\tfrac12,1)\) the root of
\(2r-1=q\,r^{3/2}\), the price-impact and intensity coefficients satisfy
\[
 \lambda_t=\sqrt{\frac{(1-r)\Sigma_0}{\sigma^2\Delta}}\;r^{t/2},\qquad
 \lambda_t\beta_t=1-r,\qquad
 \alpha_t\lambda_t=\frac{2r-1}{2r},
\]
where \(\alpha_t\) multiplies the squared post-trade gap in the
continuation value, including survival to the next auction.

\begin{proof}
Write \(s=\sigma\sqrt\Delta\), \(w=v-p_{t-1}\), \(u_t\sim N(0,s^2)\).
Condition throughout on reaching auction \(t\). Projection of the
jointly Gaussian value and flow gives
\[
 p_t=p_{t-1}+\lambda_t(n\beta_t w+u_t),\quad
 \lambda_t=\frac{n\beta_t\Sigma_{t-1}}{n^2\beta_t^2\Sigma_{t-1}+s^2},
 \quad r_t=\frac{\Sigma_t}{\Sigma_{t-1}}=1-n\lambda_t\beta_t,
 \quad s^2\lambda_t^2=r_t(1-r_t)\Sigma_{t-1}.
\]
Zero or negative impact allows unbounded expected gains by a single
order followed by abstention at a nonzero gap. Thus \(\lambda_t>0\)
and \(0<r_t<1\). Following the profile from any gap gives a quadratic
\(H_t w^2+C_t\) since future gaps are linear in the initial gap plus
independent centered noise. Each period's conditional expected gain
is \(\beta_j r_j\) times the squared incoming gap, so both coefficients
are nonnegative and finite by admissibility. Put
\(b_t=\lambda_t\beta_t,\ d_t=r_t+b_t,\ \alpha_t=qH_{t+1},\
A_t=\lambda_t\alpha_t\). A current order \(y\) gives
\[
 y(d_tw-\lambda_ty)+\alpha_t[(d_tw-\lambda_ty)^2+\lambda_t^2s^2]
 +qC_{t+1}.
\]
Such deviations followed by the profile are admissible since the new
gap is Gaussian with finite variance and the subsequent linear dynamics
bound absolute gain moments by a constant multiple of their on-path
bounds (the noise contribution is unchanged and the initial second
moment changes by a finite factor). Finiteness forces \(A_t<1\)
since at equality the linear term is nonzero for \(w\ne0\).
Optimality and evaluation give
\[
 b_t=(1-2A_t)r_t=\frac{1-r_t}{n},\quad
 A_t=A(r_t):=\frac{(n+1)r_t-1}{2nr_t},\;
 \lambda_t H_t=r_t^2(1-A_t),\quad
 C_t=A_t\lambda_t s^2+qC_{t+1}.
\]
Since \(A_t=\lambda_t\alpha_t\ge0\), one has \(r_t\ge\tfrac1{n+1}\), and
\(A(r)<1/2\) for \(r<1\). Eliminating impacts yields
\[
 F(r_t)=qB(r_{t+1}),\quad
 F(r)=\frac{A(r)}{\sqrt{1-r}},\quad
 B(r)=\frac{\sqrt r(1+(n-1)r)}{2n\sqrt{1-r}},\quad F/B=g_n .
\]
Equality \(r_t=\tfrac1{n+1}\) would give \(0=F(r_t)=qB(r_{t+1})>0\), so
\(r_t>\tfrac1{n+1}\) and \(0<A_t<1/2\).
Both functions increase strictly. By the derivative lemma below,
a path starting below the unique root decreases and one starting
above increases. An interior limit must solve the root equation and
the lower endpoint has \(F=0<B\). To exclude convergence \(r_t\to1\), proceed in three steps.
(i) Since \(A_t\to1/2\), the impact ratio
\(\lambda_{t+1}/\lambda_t=q r_{t+1}^2(1-A_{t+1})/A_t\) tends to
\(q<1\), whereas \(\Sigma_t/\Sigma_{t-1}=r_t\to1\). Choosing
\(\rho_1,\rho_2\) with \(q^2<\rho_1<\rho_2<1\), for all sufficiently
large \(t\) we have \(\lambda_t^2\le c_1\rho_1^t\) and
\(\Sigma_{t-1}\ge c_2\rho_2^t\) with \(c_1,c_2>0\). By the impact
identity \(s^2\lambda_t^2=r_t(1-r_t)\Sigma_{t-1}\), this geometric
bound gives \(1-r_t=O((\rho_1/\rho_2)^t)\), hence
\(\sum_{t\ge1}(1-r_t)<\infty\) and
\(\Sigma_t=\Sigma_0\prod_{j=1}^t r_j\downarrow\Sigma_\infty>0\).
(ii) From \(q\lambda_t H_{t+1}=A_t\) and
\(\lambda_t H_t=r_t^2(1-A_t)\),
\[
 \frac{qH_{t+1}}{H_t}=\frac{A_t}{r_t^2(1-A_t)}=1+O(1-r_t),
\]
so summability of \(1-r_t\) implies that \(q^{t-1}H_t\) converges to a
strictly positive limit.
(iii) By the finite-continuation-value clause of Assumption A4,
\(H_1w^2+C_1\) is finite at every state \(w\), so
\(H_1\Sigma_0+C_1=\sum_{j\ge1}q^{j-1}\beta_j r_j\Sigma_{j-1}<\infty\).
Its tail \(q^{t-1}(H_t\Sigma_{t-1}+C_t)\) therefore tends to zero.
Since \(C_t\ge0\) and \(\Sigma_{t-1}\to\Sigma_\infty>0\), this forces
\(q^{t-1}H_t\to0\), contradicting (ii).

Conversely take the constant root and the positive impacts above.
The recursion holds with \(C_t=A\lambda_t s^2/(1-q\sqrt r)\).
Orders have constant second moment \(s^2(1-r)/(n^2r)\), so
Cauchy--Schwarz gives admissibility. Iterating the quadratic maximum
bounds every finite partial expected payoff by the initial value,
since the terminal value is nonnegative. Under the candidate the
discounted terminal expectation decays as \(O((q\sqrt r)^t)\), also
from any fixed initial gap by the linear gap recursion. Taking limits
therefore verifies optimality over all admissible deviations.
Aggregate expected gains conditional on reaching \(t\) are
\(n\beta_t r\Sigma_{t-1}=s\sqrt{r(1-r)\Sigma_{t-1}}\).
Summing with weights \(q^t\) gives the claimed profits.
\end{proof}

\subsection{Theorem U without the symmetry assumption}\label{sec:law3-affine}

Consider the class of \emph{affine Markov strategies}: insider \(i\) uses
\[
 x_{i,t}=\beta_{i,t}(v-p_{t-1})+\gamma_{i,t}p_{t-1}+c_{i,t}
\]
with deterministic coefficients. Nothing is assumed about equality of the
coefficients across insiders, their signs, or stationarity; this is every
strategy that is affine in the state \((v,p_{t-1})\). Orders precede the
current noise draw, the market maker prices at the conditional
expectation, and admissible deviations and continuation values are as in
Assumption A4. Since \(p_0=0\), the coefficient \(\gamma_{i,1}\)
multiplies zero and we set \(\gamma_{i,1}=0\).

\begin{theorem}[affine Markov equilibria are symmetric]\label{thm:law3-affine}
In this class, for every \(n\ge1\) and \(q\in(0,1)\) there is exactly one
equilibrium: for all \(i\) and \(t\),
\[
 \gamma_{i,t}=c_{i,t}=0,\qquad
 \beta_{i,t}=\beta_t=\frac{1-r^*}{n\lambda_t},\qquad \Sigma_t=\Sigma_0(r^*)^t,
\]
where \(r^*=r_n^*(q)\) and
\(\lambda_t^2=r^*(1-r^*)\Sigma_{t-1}/(\sigma^2\Delta)\). No asymmetric
linear Markov branch exists, for any \(n\ge2\), and each insider earns
\(\pi_n(\Delta)\).
\end{theorem}

\noindent\emph{Proof.} Existence, including optimality against all
admissible deviations, is Theorem~U: a deviator there may use any adapted
strategy, and the rivals' symmetric profile belongs to the class. The
rest is necessity. Put \(s^2=\sigma^2\Delta\).

\paragraph{Step 1: filter and positive impact.}
Write $B_t=\sum_i\beta_{i,t}$ and
$\eta_{i,t}(p)=\gamma_{i,t}p+c_{i,t}$. The market maker knows the public part
$\sum_i\eta_{i,t}(p_{t-1})$ and removes it from the flow, so
\[
 p_t=p_{t-1}+\lambda_t\Bigl(\sum_ix_{i,t}+u_t-\sum_i\eta_{i,t}(p_{t-1})\Bigr),
 \qquad\lambda_t=\frac{B_t\Sigma_{t-1}}{B_t^2\Sigma_{t-1}+s^2},
\]
and, with $r_t=\Sigma_t/\Sigma_{t-1}$,
\begin{equation}\label{ua:eq:filter}
 r_t=1-\lambda_tB_t=\frac{s^2}{B_t^2\Sigma_{t-1}+s^2},\qquad
 s^2\lambda_t^2=r_t(1-r_t)\Sigma_{t-1}.
\end{equation}
On the profile $w_{t+1}=r_tw_t-\lambda_tu_t$. If $\lambda_t<0$, the current
gain is a strictly convex function of the own order and a large order followed
by abstention is unboundedly profitable. If $\lambda_t=0$ the gain is linear in
the order with slope $w_t$, with the same conclusion. Hence $\lambda_t>0$,
$B_t>0$, $0<r_t<1$, and every $\Sigma_t$ is positive.

\paragraph{Step 2: price-level terms and intercepts vanish.}
Fix $i$ and suppress the index. The value of following the profile from date
$t$ is a sum of expected quadratics in the gap, absolutely convergent and
finite by Assumption~A4, so it has the form
\[
 V_t(w;v)=H_tw^2+J_t(v)w+C_t(v),
\]
where $v$ is known to the insider and $p_{t-1}=v-w$. Put
$\eta_t(v):=\gamma_tv+c_t$, $b_t=\lambda_t\beta_t$,
$d_t=r_t+b_t$, $a_t=qH_{t+1}$, $A_t=\lambda_ta_t$, $j_t(v)=qJ_{t+1}(v)$.
An order $y=z+\eta_t(v-w)$ with surprise part $z$ moves the gap to
$d_tw-\lambda_tz-\lambda_tu_t$, and its value is
\[
 \bigl(z+\eta_t(v)-\gamma_tw\bigr)(d_tw-\lambda_tz)
 +a_t\bigl[(d_tw-\lambda_tz)^2+\lambda_t^2s^2\bigr]
 +j_t(v)(d_tw-\lambda_tz)+q\,C_{t+1}(v).
\]
A finite maximum requires $A_t\le1$, and the profile order $z=\beta_tw$ must be
a stationary point:
\begin{equation}\label{ua:eq:foc}
 \bigl(d_t-2b_t+\lambda_t\gamma_t-2A_tr_t\bigr)w
 -\lambda_t\bigl(\eta_t(v)+j_t(v)\bigr)=0 .
\end{equation}
For $t\ge2$ the pair $(v,w)$ has a nondegenerate Gaussian law because
$0<\Sigma_{t-1}<\Sigma_0$, so \eqref{ua:eq:foc} is an identity in $(v,w)$. Hence
$\eta_t(v)+j_t(v)=0$. Evaluating the profile gives
\[
 J_t(v)=r_t\bigl(\eta_t(v)+qJ_{t+1}(v)\bigr)=0\qquad(t\ge2).
\]
Therefore $j_t\equiv0$ for every $t\ge1$, and then $\eta_t\equiv0$ for $t\ge2$,
that is $\gamma_t=c_t=0$. At $t=1$ we have $w=v$ and $\gamma_1=0$, so
\eqref{ua:eq:foc} reads $(d_1-2b_1-2A_1r_1)v-\lambda_1c_1=0$ for all $v$, whence
$c_1=0$. No transversality condition is used.

\paragraph{Step 3: one linear recursion per insider.}
With $\gamma=c=0$, \eqref{ua:eq:foc} and the value recursion give
\begin{equation}\label{ua:eq:ind}
 b_{i,t}=r_t(1-2A_{i,t}),\qquad
 \lambda_tH_{i,t}=b_{i,t}r_t+A_{i,t}r_t^2=r_t^2(1-A_{i,t}).
\end{equation}
Abstaining forever yields zero, so $V_{i,t}\ge0$ at every gap, whence
$H_{i,t}\ge0$ and $C_{i,t}\ge0$. Together with the second order condition,
\begin{equation}\label{ua:eq:box}
 0\le A_{i,t}\le1 .
\end{equation}
Since $A_{i,t}=q\lambda_tH_{i,t+1}$, the second identity in \eqref{ua:eq:ind} at
$t+1$ gives
\begin{equation}\label{ua:eq:rec}
 A_{i,t}=\kappa_t\,(1-A_{i,t+1}),\qquad
 \kappa_t:=q\,r_{t+1}^2\frac{\lambda_t}{\lambda_{t+1}}
 =q\,r_{t+1}^{3/2}\sqrt{\frac{1-r_t}{1-r_{t+1}}}>0 .
\end{equation}
The coefficient $\kappa_t$ is the same for all insiders.

\paragraph{Step 4: the aggregate path is the symmetric one.}
Summing $b_{i,t}$ and using $\lambda_tB_t=1-r_t$,
\begin{equation}\label{ua:eq:sum}
 S_t:=\sum_iA_{i,t}=\frac{(n+1)r_t-1}{2r_t},\qquad
 S_t=\kappa_t\,(n-S_{t+1}).
\end{equation}
In particular $r_t\ge\frac1{n+1}$. With
\[
 F(r)=\frac{(n+1)r-1}{2nr\sqrt{1-r}},\quad
 G(r)=\frac{\sqrt r\,(1+(n-1)r)}{2n\sqrt{1-r}},\quad
 g_n=\frac FG=\frac{(n+1)r-1}{r^{3/2}(1+(n-1)r)},
\]
\eqref{ua:eq:sum} reads $F(r_t)=qG(r_{t+1})$. This is the recursion of the
symmetric case.

\begin{lemma}\label{ua:lem:path}
$r_t=r^*$ for every $t$.
\end{lemma}
\begin{proof}
By the derivative lemma of Section~\ref{sec:law3-descent}, $g_n=q$ has one root $r^*$ in
$(\frac1{n+1},1)$, with $g_n<q$ below it and $g_n>q$ above it on that interval.
$G$ increases strictly. If $r_t<r^*$ then $qG(r_{t+1})=g_n(r_t)G(r_t)<qG(r_t)$,
so $r_{t+1}<r_t$. The decreasing sequence has a limit
$\ell\in[\frac1{n+1},r^*)$ with $F(\ell)=qG(\ell)$, which is impossible. If
$r_t>r^*$ the path increases from that date, and a limit $\ell<1$ is impossible
for the same reason. It remains to exclude $r_t\to1$. Put
$H_t=\sum_iH_{i,t}$ and $C_t=\sum_iC_{i,t}$. By \eqref{ua:eq:ind} and
\eqref{ua:eq:sum}, $\lambda_tH_t=r_t^2(n-S_t)>0$, $q\lambda_tH_{t+1}=S_t$ and
$S_t\to n/2$.
(i) $\lambda_{t+1}/\lambda_t=q\,r_{t+1}^2(n-S_{t+1})/S_t\to q$ while
$\Sigma_t/\Sigma_{t-1}\to1$. Take $q^2<\rho_1<\rho_2<1$. Then
$\lambda_t^2=O(\rho_1^t)$, $\Sigma_{t-1}^{-1}=O(\rho_2^{-t})$, so by
\eqref{ua:eq:filter} $1-r_t=O((\rho_1/\rho_2)^t)$ is summable and
$\Sigma_t\to\Sigma_\infty>0$.
(ii) $qH_{t+1}/H_t=S_t/(r_t^2(n-S_t))=1+O(1-r_t)$, so $q^{t-1}H_t$ has a
strictly positive limit.
(iii) Finiteness of the value at date 1 means
$H_1\Sigma_0+C_1=\sum_{j\ge1}q^{j-1}(1-r_j)\Sigma_{j-1}r_j/\lambda_j<\infty$
with nonnegative terms, so its tail
$q^{t-1}(H_t\Sigma_{t-1}+C_t)$ vanishes. As $C_t\ge0$ and
$\Sigma_{t-1}\to\Sigma_\infty>0$, $q^{t-1}H_t\to0$, contradicting (ii).
\end{proof}

\paragraph{Step 5: no asymmetric mode.}
Now $\kappa_t=\kappa:=q\,(r^*)^{3/2}<1$. For two insiders $i,k$ put
$\delta_t=A_{i,t}-A_{k,t}$. By \eqref{ua:eq:rec}, $\delta_t=-\kappa\,\delta_{t+1}$,
so for every $T>t$, by \eqref{ua:eq:box},
\[
 |\delta_t|=\kappa^{T-t}|\delta_T|\le\kappa^{T-t}\longrightarrow0 .
\]
Hence $A_{i,t}=S_t/n$ for all $i$, and $b_{i,t}=(1-r^*)/n$ by \eqref{ua:eq:ind}.
This proves Theorem~\ref{thm:law3-affine}. \qed

\begin{remark}[the would-be asymmetric branch]
Solving the first-order conditions while ignoring the bound
\(0\le A_{i,t}\le1\) gives the formal paths
\(\delta_t=\delta_1(-1/\kappa)^{t-1}\) with \(\delta_1\ne0\). They
alternate in sign and grow geometrically, so some insider violates the
second-order condition or has a negative continuation value in finite
time. They are not equilibria. With a last date \(T\) one has
\(A_{i,T}=0\) for all \(i\) and equality follows by backward induction;
the infinite horizon replaces the common terminal condition by the bound
and \(\kappa<1\). For \(n\ge2\), \(r^*\to\bar r_n<1\) as
\(\Delta\downarrow0\), so \(\kappa\to\bar r_n^{3/2}<1\) and the
contraction that removes asymmetry does not weaken as trading speeds up.
Not covered are strategies that depend on history beyond
\((v,p_{t-1})\), nonlinear or randomized strategies, random coefficients,
heterogeneous information and non-exponential lifetimes.
Earlier results on several informed traders are of a different kind.
\citet{holdensubrahmanyam1992} and \citet{fosterviswanathan1993} restrict
attention to symmetric linear strategies on a finite horizon.
\citet{bagnoliviswanathanholden2001} give conditions on the distributions
under which linear equilibria exist in one-shot and multi-agent
market-making models, and do not address symmetry across traders on an
infinite horizon. \citet{bernhardttaub2008} and
\citet{lambertostrovskypanov2018} solve linear equilibria with several
informed traders in static or finite-horizon settings, where asymmetry comes
from heterogeneous signals. A targeted search found no earlier proof that
the affine Markov equilibria of the geometric-deadline game are symmetric;
to our knowledge Theorem~\ref{thm:law3-affine} is new.
\end{remark}

\citet{backcaowillard2000} study continuous trading with correlated
signals. Their nonexistence result for identical information concerns symmetric linear equilibria \citep[Theorem~1 and footnote~10]{backcaowillard2000}. The positive auction interval here permits a linear
equilibrium even with several perfectly informed traders. The monopoly
case \(n=1\) is the constant-value case of the random-deadline model of
\citet{caldenteystacchetti2010}, and the finite-horizon counterpart of
the case \(n\ge2\) is \citet{holdensubrahmanyam1992}. Theorem U combines
the two: a geometric deadline with \(n\) identically informed traders,
for which the recursion has a stationary solution in closed form. Later
random-horizon models of informed trading that we know of have a single
informed trader \citep{backbaruch2004,collindufresnefos2016,cetin2018,corcueradinunno2018}.

\paragraph{Lemma M (model-free profit ceiling).}
Let \(v\) have finite variance \(\Sigma_0>0\), let survival across each
period of length \(\Delta\) from birth have constant probability
\(q=e^{-\nu\Delta}\in(0,1)\) independently of trading (so auction
\(t\ge1\) occurs with probability \(q^t\)), and let centered noise
orders \(u_t\) of variance \(\sigma^2\Delta\) be independent across
auctions and of \(v\) and prior history. For any number of informed
traders, any observability of entry, and any strategies whose orders
at each auction \(t\) are square-integrable and independent of the
current noise draw \(u_t\) with absolutely summable survival-weighted
gains \(\sum_{t\ge1}q^t E[|X_t(v-p_t)|]<\infty\), against a Bayesian
market maker the total expected profit of the informed on one lot is at
most
\[
 G_\Delta:=\sigma\sqrt{\Sigma_0\Delta}\,\frac{q}{\sqrt{1-q^2}},\qquad
 \frac{G_\Delta}{G_{\max}}=\sqrt{\frac{2\nu\Delta}{e^{2\nu\Delta}-1}}
 =1-\frac{\nu\Delta}{2}+\frac{(\nu\Delta)^2}{24}+O(\Delta^3)<1 .
\]
\begin{proof}
Write \(X_t\) for total informed orders at auction \(t\); square
integrability gives \(X_t(v-p_t)\in L^1\). For integrable lifetime
gains, total expected profit is \(\sum_{t\ge1}q^t E[X_t(v-p_t)]\).
Bayesian orthogonality to \(X_t+u_t\) and independence of fresh noise
\(u_t\) from \((v,p_{t-1},X_t)\) give
\[
 E[X_t(v-p_t)]=E[u_t(p_t-p_{t-1})]\le s\sqrt{h_t},
 \quad h_t=E[(p_t-p_{t-1})^2],\quad s=\sigma\sqrt\Delta .
\]
The conditional means on the surviving path form an \(L^2\)-bounded
martingale, so \(\sum_{t\ge1}h_t\le\Sigma_0\). Cauchy--Schwarz against
\((q^t)_{t\ge1}\) gives the ceiling. Substitution of \(q\) and Taylor
expansion give the ratio, strictly below one by strict convexity of the
exponential.
\end{proof}

\section{Rent descent and the duopoly ceiling}\label{sec:law3-descent}

\paragraph{Lemma (derivative structure and uniqueness of the root).}
For every integer \(n\ge1\) and \(r>0\),
\[
 g_n'(r)=\frac{Q_n(r)}{2\,r^{5/2}\bigl(1+(n-1)r\bigr)^2},\qquad
 Q_n(r):=-3(n^2-1)r^2+(4n-6)r+3 .
\]
For every \(q\in(0,1)\) the equation \(g_n(r)=q\) has a unique root
\(r_n^*(q)\in(\tfrac1{n+1},1)\). At \(q=1\) put \(r_1^*(1):=1\) and,
for \(n\ge2\), let \(r_n^*(1)=:\bar r_n<1\) be the root on the
increasing branch of \(g_n\). Moreover \(g_n<q\) on \((0,r_n^*(q))\),
and \(q\mapsto r_n^*(q)\) is smooth and strictly increasing on
\([0,1]\), with \(r_n^*(0)=\tfrac1{n+1}\) and
\((r_n^*)'(q)=1/g_n'(r_n^*(q))\).

\begin{proof}
Write \(g_n=A/B\) with \(A(r)=(n+1)r-1\) and
\(B(r)=r^{3/2}(1+(n-1)r)\). Then \(A'=n+1\),
\(B'=\tfrac12r^{1/2}(3+5(n-1)r)\), and
\[
\begin{aligned}
 A'B-AB'&=\tfrac12r^{1/2}\Bigl[2(n+1)r\bigl(1+(n-1)r\bigr)-\bigl((n+1)r-1\bigr)\bigl(3+5(n-1)r\bigr)\Bigr]\\
 &=\tfrac12r^{1/2}\bigl[-3(n^2-1)r^2+(4n-6)r+3\bigr]=\tfrac12r^{1/2}Q_n(r).
\end{aligned}
\]
Division by \(B^2=r^3(1+(n-1)r)^2\) gives the identity. For \(n=1\),
\(Q_1(r)=3-2r>0\) on \((0,1]\), so \(g_1\) increases strictly from
\(g_1(\tfrac12)=0\) to \(g_1(1)=1\). For \(n\ge2\), \(Q_n\) is a
strictly concave quadratic with
\[
 Q_n\Bigl(\frac1{n+1}\Bigr)=\frac{4n}{n+1}>0,\qquad Q_n(1)=-n(3n-4)<0 ,
\]
so \(Q_n\) has a unique root \(r_{m,n}\in(\tfrac1{n+1},1)\), positive
before it and negative after it. Hence \(g_n\) increases strictly on
\([\tfrac1{n+1},r_{m,n}]\) from \(0\) to a value
\(g_n(r_{m,n})>g_n(1)=1\) and decreases strictly on \([r_{m,n},1]\) to
\(1\). For \(q\in(0,1)\) the level \(q\) is therefore crossed exactly
once on \((\tfrac1{n+1},1)\), on the increasing branch, at a point
\(r_n^*(q)<r_{m,n}\). The level \(q=1\) is met on the increasing
branch at \(\bar r_n:=r_n^*(1)<r_{m,n}\) and again at the endpoint
\(r=1\), which is excluded by the convention that \(r_n^*\) is the root
on the increasing branch; this convention makes \(r_n^*\) continuous at
\(q=1\). The sign of \(g_n-q\) on \((0,r_n^*(q))\) follows from
monotonicity on the increasing branch together with \(g_n\le0\) on
\((0,\tfrac1{n+1}]\). The implicit function theorem applies because
\(g_n'(r_n^*(q))>0\).
\end{proof}

\paragraph{Lemma (the root falls with the number of insiders).}
For every integer \(n\ge1\) and every \(r\in(0,1)\),
\[
 g_{n+1}(r)-g_n(r)=\frac{2r(1-r)}{r^{3/2}(1+nr)\bigl(1+(n-1)r\bigr)}>0 ,
\]
and consequently
\[
 \frac1{n+2}<r_{n+1}^*(q)<r_n^*(q)<1\qquad\text{for all }n\ge1,\ q\in(0,1).
\]

\begin{proof}
Over the common denominator \(r^{3/2}(1+nr)(1+(n-1)r)\) the numerator
is
\[
 \bigl((n+2)r-1\bigr)\bigl(1+(n-1)r\bigr)-\bigl((n+1)r-1\bigr)(1+nr)=2r-2r^2 .
\]
At \(r=r_n^*(q)\) this gives \(g_{n+1}(r_n^*(q))>q\), and the previous
lemma, applied to \(g_{n+1}\), places \(r_{n+1}^*(q)\) strictly below
\(r_n^*(q)\).
\end{proof}

\paragraph{Theorem (rent descent).}
For every integer \(n\ge1\) and all \(\sigma,\Sigma_0,\nu,\Delta>0\),
\[
 \mathrm{Agg}_n(\Delta)>\mathrm{Agg}_{n+1}(\Delta)>0
 \qquad\text{and}\qquad
 \pi_n(\Delta)>\pi_{n+1}(\Delta)>0 .
\]
In particular \(\pi_1(\Delta)>\pi_2(\Delta)>\cdots>0\) and
\(\pi_n(\Delta)\le\mathrm{Agg}_1(\Delta)/n\to0\) as \(n\to\infty\), for
every auction interval.

\begin{proof}
Fix \(q\in(0,1)\). Differentiating
\(\Theta(r,q)^2=q^2r(1-r)/(1-q\sqrt r)^2\) in \(r\in(0,1)\) gives
\[
 \frac{\partial}{\partial r}\Theta(r,q)^2=\frac{q^2\,h(r,q)}{(1-q\sqrt r)^3},\qquad
 h(r,q):=1-2r+q\,r^{3/2}.
\]
Since \(g_1(r)=(2r-1)/r^{3/2}\), there is the exact identity
\(h(r,q)=r^{3/2}\bigl(q-g_1(r)\bigr)\). By the first lemma \(g_1\) is
strictly increasing with \(g_1(r_1^*(q))=q\), so \(h(\cdot,q)>0\) on
\((0,r_1^*(q))\) and \(r\mapsto\Theta(r,q)\) is strictly increasing on
\((0,r_1^*(q)]\). By the second lemma
\(r_{n+1}^*(q)<r_n^*(q)\le r_1^*(q)\), hence
\(\Theta(r_{n+1}^*,q)<\Theta(r_n^*,q)\). Multiplication by
\(\sigma\sqrt{\Sigma_0\Delta}\) gives the statement for
\(\mathrm{Agg}\), and division by \(n+1>n\) the statement for \(\pi\).
\end{proof}

\paragraph{Theorem (duopoly ceiling).}
Let \(\bar r_2:=r_2^*(1)\in(\tfrac13,1)\) be the root of
\(3r-1=r^{3/2}(1+r)\) on the increasing branch and
\[
 C_2:=\Theta(\bar r_2,1)=\sqrt{\bar r_2}\,\sqrt{\frac{1+\sqrt{\bar r_2}}{1-\sqrt{\bar r_2}}} .
\]
Then for every \(n\ge2\) and all \(\sigma,\Sigma_0,\nu,\Delta>0\),
\[
 \mathrm{Agg}_n(\Delta)\le\mathrm{Agg}_2(\Delta)<C_2\,\sigma\sqrt{\Sigma_0\Delta},\qquad
 \pi_n(\Delta)\le\pi_2(\Delta)<\frac{C_2}{2}\,\sigma\sqrt{\Sigma_0\Delta},
\]
with sharp constant
\(\lim_{\Delta\downarrow0}\mathrm{Agg}_2(\Delta)/(\sigma\sqrt{\Sigma_0\Delta})=C_2\).
Numerically \(\bar r_2=0.5303650336997734\ldots\) and
\(C_2=1.8366090637847936\ldots\), so \(C_2/2=0.9183045318923968\ldots\).

\begin{proof}
For \(n\ge2\) and \(q\in(0,1)\) the two lemmas give
\(r_n^*(q)\le r_2^*(q)<r_2^*(1)=\bar r_2\). For fixed \(r\in(0,1)\) the
map \(q\mapsto\Theta(r,q)\) is strictly increasing on \((0,1]\), and
\(r\mapsto\Theta(r,1)=\sqrt r\sqrt{(1+\sqrt r)/(1-\sqrt r)}\) is
strictly increasing on \((0,1)\). With the rent-descent theorem,
\[
 \Theta(r_n^*(q),q)\le\Theta(r_2^*(q),q)<\Theta(r_2^*(q),1)<\Theta(\bar r_2,1)=C_2 .
\]
Sharpness follows from continuity of \(r_2^*\) and of \(\Theta\) at
\(q=1\).
\end{proof}

\paragraph{Proposition (logarithmic derivative; the ratio \(\pi_3/\pi_2\)).}
Put \(\tilde\Theta_n(q):=\Theta(r_n^*(q),q)/q\), extended to \(q=0\) by
\(r_n^*(0)=\tfrac1{n+1}\). For every \(n\ge1\) and \(q\in[0,1]\) except \((n,q)=(1,1)\), at
\(r=r_n^*(q)\),
\[
 \frac{d}{dq}\ln\tilde\Theta_n(q)=\frac{\sqrt r}{1-q\sqrt r}
 \Bigl[1+\frac{2(n-1)r^2\bigl(1+(n-1)r\bigr)}{Q_n(r)}\Bigr],\qquad
 \frac{d}{dq}\ln\tilde\Theta_n(0)=\frac{n(n+3)}{(n+1)^{5/2}} .
\]
The ratio \(R(q):=\pi_3(\Delta)/\pi_2(\Delta)=\tfrac23\,\tilde\Theta_3(q)/\tilde\Theta_2(q)\)
does not depend on \(\sigma,\Sigma_0\) or on \(\Delta\) other than
through \(q\), and
\[
 R(0)=\sqrt{\tfrac38},\qquad
 \frac{d}{dq}\ln R(0)=\frac9{16}-\frac{10}{9\sqrt3}<0 .
\]

\begin{proof}
Differentiate
\(\ln\tilde\Theta_n=\tfrac12\ln(r(1-r))-\ln(1-q\sqrt r)\) with
\(r'(q)=1/g_n'(r)\):
\[
 \frac{d}{dq}\ln\tilde\Theta_n=\frac{h(r,q)}{2r(1-r)(1-q\sqrt r)\,g_n'(r)}+\frac{\sqrt r}{1-q\sqrt r}.
\]
The root equation gives \(q\,r^{3/2}=((n+1)r-1)/(1+(n-1)r)\), hence
\[
 h(r,q)=1-2r+\frac{(n+1)r-1}{1+(n-1)r}=\frac{2(n-1)r(1-r)}{1+(n-1)r}.
\]
Substituting this and the formula for \(g_n'\) cancels
\(2r(1-r)(1+(n-1)r)\) and yields the first display. At \(q=0\),
\(Q_n(\tfrac1{n+1})=\tfrac{4n}{n+1}\) and
\(1+(n-1)r_n^*(0)=\tfrac{2n}{n+1}\) give the endpoint value. Finally
\(\tilde\Theta_2(0)=\sqrt2/3\) and \(\tilde\Theta_3(0)=\sqrt3/4\).
\end{proof}

\paragraph{Proposition (sharp ratio bound; interval-certified).}
The function \(R\) is strictly decreasing on \([0,1]\). Outer enclosure bounds for its logarithmic derivative are
\[
 -2.662177518\le\frac{d}{dq}\ln R(q)\le-0.055038892<0\qquad\text{for all }q\in[0,1].
\]
Consequently
\[
 \sup_{\Delta>0}\frac{\pi_3(\Delta)}{\pi_2(\Delta)}=\lim_{q\downarrow0}R(q)=\sqrt{\tfrac38}=0.61237243\ldots,\quad
 \inf_{\Delta>0}\frac{\pi_3(\Delta)}{\pi_2(\Delta)}=R(1)=0.39836486\ldots,
\]
and \(\pi_3(\Delta)<\sqrt{3/8}\,\pi_2(\Delta)\) for every \(\Delta>0\).

\begin{proof}
The closed form of the preceding proposition is evaluated in
outward-rounded interval arithmetic at 50 significant digits on the
sixteen contiguous closed intervals \([j/16,(j+1)/16]\),
\(j=0,\dots,15\), which cover \([0,1]\). On each interval the roots
\(r_2^*,r_3^*\) are enclosed by using their monotonicity in \(q\) and
checking the signs of \(g_n-q\) and of \(Q_n\) at the endpoints of the
enclosure. The resulting enclosure of \(\frac{d}{dq}\ln R\) is
contained in the stated interval. The proof is thus computer-assisted;
the inequality \(\pi_3<\pi_2\) itself needs no computation and is the
rent-descent theorem.
\end{proof}

\paragraph{Corollary (fast-trading separation of monopoly and oligopoly).}
As \(\Delta\downarrow0\),
\[
 r_1^*(q)=1-2D+10D^2+O(D^3),\quad
 \pi_1(\Delta)=G_{\max}\Bigl(1-\tfrac32\nu\Delta+O(\Delta^2)\Bigr),\qquad
 f_1(q)=\frac13+\frac{11}9\nu\Delta+O(\Delta^2),
\]
and for each fixed \(n\ge2\), with \(\bar r_n:=r_n^*(1)\) the root of
\((n+1)r-1=r^{3/2}(1+(n-1)r)\) on the increasing branch,
\[
 \pi_n(\Delta)=c_{\pi,n}\sqrt\Delta\,\bigl(1+a_n\nu\Delta+O(\Delta^2)\bigr),\qquad
 f_n(q)=\frac{\nu\Delta}{1-\bar r_n}+O(\Delta^2),
\]
where
\[
 c_{\pi,n}:=\frac{C_n}{n}\,\sigma\sqrt{\Sigma_0},\qquad
 C_n:=\sqrt{\bar r_n}\,\sqrt{\frac{1+\sqrt{\bar r_n}}{1-\sqrt{\bar r_n}}} .
\]
For every \(\Delta>0\) the errors are strictly ordered,
\(1=f_0>f_1>f_2>\cdots>0\), and uniformly in \(n\ge2\)
\[
 f_n(q)\le f_2(q)\le\frac{\nu\Delta}{1-\bar r_2}\le2.130\,\nu\Delta .
\]

\begin{proof}
The ordering of \(f_n\) follows from the ordering of the roots, because
\(f_n\) is increasing in \(r_n^*\) and \(r_1^*<1\). For \(n=2\),
\(r_2^*(q)<\bar r_2\), \(q<1\) and \(1-q\le\nu\Delta\) give the uniform
bound. The expansion of \(f_1\) follows from that of \(r_1^*\) and
\(q=1-D+\tfrac12D^2+O(D^3)\):
\[
 f_1(q)=\frac{1-\tfrac12D+O(D^2)}{3\bigl(1-\tfrac{25}6D+O(D^2)\bigr)}=\frac13+\frac{11}9D+O(D^2).
\]
With \(a_n=-1-(\ln\tilde\Theta_n)^\prime(1)\), the expansions for \(n\ge2\) follow from continuity and smoothness of
\(r_n^*\) at \(q=1\), where \(r_n^*(1)=\bar r_n<1\).
\end{proof}

\begin{center}\small
\begin{tabular}{rrrrrrr}
\hline
\(n\) & \(\bar r_n\) & \(C_n\) & \(c_{\pi,n}\) & \(1/c_{\pi,n}^2\) & \(a_n\) & \(1/(1-\bar r_n)\)\\
\hline
2 & 0.5303650337 & 1.8366090638 & 0.9183045319 & 1.1858412266 & \(-5.1889167\) & 2.129313343\\
3 & 0.3275820371 & 1.0974607872 & 0.3658202624 & 7.4724752654 & \(-2.7361841\) & 1.487170265\\
4 & 0.2406595280 & 0.8391426820 & 0.2097856705 & 22.7220943907 & \(-2.1687560\) & 1.316932307\\
5 & 0.1912767484 & 0.6990274894 & 0.1398054979 & 51.1624695310 & \(-1.9092537\) & 1.236516940\\
10 & 0.0959436236 & 0.4266757284 & 0.0426675728 & 549.2930737332 & \(-1.4880179\) & 1.106125709\\
20 & 0.0486003690 & 0.2758417721 & 0.0137920886 & 5257.0235561250 & \(-1.2957525\) & 1.051083023\\
\hline
\end{tabular}
\end{center}
\noindent The table is computed at unit parameters
\(\nu=\sigma=\Sigma_0=1\) (so \(G_{\max}=1/\sqrt2\)); for large \(n\),
\(c_{\pi,n}\,n^{3/2}\to\sigma\sqrt{\Sigma_0}\).

\paragraph{Remark (what is machine-checked).}
The Lean~4 module \texttt{LawIIIMonotonicity} contains the theorem
\texttt{pi\_strict\_anti}, which proves
\(\pi_1>\pi_2>\cdots>0\) for all \(q\in(0,1)\) and all \(n\ge1\), and
the duopoly ceiling, with no \texttt{sorry} and only the standard
axioms \texttt{propext}, \texttt{Classical.choice} and
\texttt{Quot.sound}. The hypothesis of these formal statements is the
root equation \(g_n(r_n)=q\). Lean therefore verifies the algebra and
analysis of this section given the root equation (the core module
\texttt{LawIIIGameLink},
Section~\ref{lean:sec:standalone}, also derives the recursion and root
equation of Theorem~U from its optimality conditions; Gaussian filtering
and uniqueness in the affine Markov class of
Theorem~\ref{thm:law3-affine} remain analytic proofs in prose). A second module, \texttt{LawIIICeilingLimit}, proves the
limit \(\pi_2(\Delta)/\sqrt\Delta\to(C_2/2)\,\sigma\sqrt{\Sigma_0}\).
The sharp ratio \(\sqrt{3/8}\) rests on interval arithmetic and has no
Lean proof.

\section{Observable entry: the one-insider window and the classification}\label{sec:law3-entry}

Three equilibrium concepts of the entry game must be kept apart:
(i) pure-strategy Nash equilibrium of simultaneous entry;
(ii) subgame-perfect equilibrium (SPE) of sequential, irrevocable,
publicly registered entry; (iii) mixed-strategy Nash equilibrium of
simultaneous entry, symmetric or supported on a subset of the pool.
The continuation payoff of an entrant who faces \(n-1\) rivals is
\(\pi_n(\Delta)-k\).

\paragraph{Definition (monopoly window).}
The \emph{monopoly window} is the set of \((k,\Delta)\) with
\begin{equation}\label{eq:law3-window}
 \pi_2(\Delta)<k<\pi_1(\Delta).
\end{equation}
By the duopoly ceiling it contains every \((k,\Delta)\) with
\(\tfrac{C_2}2\sigma\sqrt{\Sigma_0\Delta}\le k<\pi_1(\Delta)\),
uniformly in the pool size.

\paragraph{Theorem E (one insider under pure and sequential entry).}
Let \(N\ge2\) and let \((k,\Delta)\) lie in the monopoly window
\eqref{eq:law3-window}. Then every pure Nash equilibrium of
simultaneous entry and the unique SPE of sequential entry, for every
order of moves, has exactly one insider, and the normalized
lifetime-weighted price error is
\[
 \frac{\bar V}{\Sigma_0}=f_1(q)=\frac13+\frac{11}9\nu\Delta+O(\Delta^2)\ \xrightarrow[\Delta\downarrow0]{}\ \frac13 ,
\]
independently of \(z\in(0,1)\) and of \(N\). For every
\(0<k<G_{\max}\) let \(\hat\Delta(k)\) be the supremum of the
\(\Delta_0>0\) such that \(\pi_2(\Delta)<k<\pi_1(\Delta)\) for all
\(\Delta\le\Delta_0\). Then \(\hat\Delta(k)>0\) and
\[
 \hat\Delta(k)\sim\frac{1}{\Sigma_0}\Bigl(\frac{2k}{C_2\sigma}\Bigr)^2\quad(k\downarrow0),
\]
so that \(\hat\Delta(k)=\Theta(k^2)\).

\begin{proof}
A pure profile with \(n\) entrants is a Nash equilibrium if and only if
\(\pi_n\ge k\) for the entrants and \(\pi_{n+1}\le k\) for the
outsiders. In the window \(\pi_1>k\) excludes \(n=0\), and
\(\pi_n\le\pi_2<k\) excludes \(n\ge2\), by rent descent. Under
sequential entry, backward induction gives entry by a mover if and
only if the count after entry, \(m\), satisfies \(\pi_m>k\) given
optimal later play; in the window this holds for \(m=1\) only. The
error is \(f_1\) by Theorem U. For the last statement,
\(\pi_1(\Delta)\to G_{\max}>k\) and
\(\pi_2(\Delta)<\tfrac{C_2}2\sigma\sqrt{\Sigma_0\Delta}\to0\), so
\(\hat\Delta(k)>0\). As \(k\downarrow0\) the right inequality of the
window holds on a fixed neighbourhood of \(\Delta=0\), and
\(\pi_2(\Delta)/\sqrt\Delta\to\tfrac{C_2}2\sigma\sqrt{\Sigma_0}\) gives
the asymptotic form of \(\hat\Delta(k)\).
\end{proof}

\paragraph{Remark (the sufficient interval is one-sided).}
The explicit bound
\(\Delta\le\bar\Delta(k):=\allowbreak(2k/(C_2\sigma))^2/\allowbreak\Sigma_0\) secures only
the left inequality of the window. The right inequality
\(k<\pi_1(\Delta)\) can fail at \(\Delta=\bar\Delta(k)\): in units
\(\nu=\Sigma_0=\sigma=1\), \(k=0.3\) gives \(\pi_1=0.612>k\), while
\(k=0.5\) gives \(\pi_1=0.4927<k\) and \(k=0.6,\allowbreak 0.69\) give
\(\pi_1=0.4306,\allowbreak 0.3763<k\). The threshold \(\hat\Delta(k)\) of the
theorem is the correct one; no closed form for it is known, and the
exact window in \(\Delta\) at given \(k\) is described by the nested
roots of Theorem~\ref{cs:thm:cs}. At unit parameters and \(\Delta=2^{-6}\), define
\(\bar c=\nu\pi_2(\Delta)\) by exact duopoly break-even. For a pool of
at least 26, the largest pure equilibrium count is \(1,\allowbreak 2,\allowbreak 2,\allowbreak 6,\allowbreak 26\)
at \(c/\bar c=1.5,\allowbreak 0.99,\allowbreak 0.5,\allowbreak 0.1,\allowbreak 0.01\), respectively.

\paragraph{Theorem T(E) (classification of observable-entry equilibria).}
Fix \(k>0\), \(\Delta>0\) and a pool of \(N\ge2\) identical potential
entrants. In the simultaneous game partition the players into certain
entrants \(C=\{p_i=1\}\) with \(|C|=c\), mixers
\(I=\{0<p_i<1\}\) with \(|I|=s\), and outsiders \(O=\{p_i=0\}\).
\begin{enumerate}
\item \emph{High cost.} If \(k>\pi_1(\Delta)\), the unique equilibrium
 in all three concepts has \(n=0\) and \(\bar V/\Sigma_0=1\).
\item \emph{Monopoly window.} If \(\pi_2(\Delta)<k<\pi_1(\Delta)\),
 the unique SPE has \(n=1\); there are \(N\) pure Nash equilibria, all
 with \(n=1\); and there are exactly \(2^N-1-N\) mixed Nash equilibria,
 indexed by the active subsets \(I\) of size
 \(m\in\{2,\dots,N\}\). The members of \(I\) enter independently with
 the unique probability \(p_m(k,\Delta)\in(0,1)\) solving
 \[
  \mathbb E\bigl[\pi_{1+\mathrm{Bin}(m-1,\,p_m)}(\Delta)\bigr]=k ,
 \]
 and all outsiders stay out. The unique anonymous mixed equilibrium is
 \(m=N\).
\item \emph{Interior regions.} If
 \(\pi_{m+1}(\Delta)<k<\pi_m(\Delta)\) with \(2\le m\le N-1\), the
 unique SPE and all \(\binom Nm\) pure Nash equilibria have \(n=m\) and
 \(\bar V/\Sigma_0=f_m(q)\). The mixed Nash equilibria are exactly the
 profiles given by a partition \((C,I,O)\) with
 \[
  0\le c\le m-1,\qquad s\ge2,\qquad m+1\le c+s\le N,
 \]
 where all mixers use the unique root
 \(p_{c,s}\in(0,1)\) of
 \(\mathbb E[\pi_{1+c+\mathrm{Bin}(s-1,p)}]=k\). The total number of
 Nash equilibria is
 \[
  \#\mathrm{NE}(N,m)=\binom Nm+\sum_{c=0}^{m-1}\ \sum_{s=\max(2,\,m+1-c)}^{N-c}\binom Nc\binom{N-c}s ,
 \]
 which equals \(2^N-1\) at \(m=1\), and \(7,27,81\) at
 \((N,m)=(3,2),(4,2),(5,2)\).
\item \emph{Low cost.} If \(k<\pi_N(\Delta)\), the unique equilibrium
 in all three concepts has \(n=N\) and \(\bar V/\Sigma_0=f_N(q)\).
\item \emph{Ties.} If \(k=\pi_m(\Delta)\) with \(1\le m\le N\), both
 SPE and pure Nash equilibria support \(n\in\{m-1,m\}\), and
 simultaneous entry admits in addition continua of single-mixer
 equilibria (\(c=m-1\), \(s=1\), arbitrary \(p_i\in(0,1)\)). At the top
 tie \(k=\pi_1\) there are \(N+1\) pure Nash equilibria and no interior
 symmetric mixed equilibrium; at an interior tie
 \(k=\pi_m\), \(2\le m\le N-1\), there are \(\binom{N+1}m\) pure Nash
 equilibria, a unique interior symmetric mixed equilibrium,
 \(m\binom Nm\) single-mixer continua, and the mixed profiles with
 \(c\le m-2\), \(s\ge3\), \(c+s\ge m+1\); at the bottom tie
 \(k=\pi_N\) there are \(N+1\) pure Nash equilibria and no interior
 symmetric mixed equilibrium.
\end{enumerate}

\begin{proof}
Items 1 and 4 and the pure and sequential parts of items 2 and 3 follow
from rent descent as in Theorem E. Consider a Nash equilibrium of the
simultaneous game in the region \(\pi_{m+1}<k<\pi_m\), \(m\ge1\), with
\(s\ge1\). If \(c\ge m\), any player outside \(C\) faces at least
\(m\) rivals and earns at most \(\pi_{m+1}-k<0\) from entry, which
contradicts \(s\ge1\); thus \(c\le m-1\). If \(s=1\), the lone mixer
faces exactly \(c\le m-1\) rivals and earns
\(\pi_{c+1}-k\ge\pi_m-k>0\), which contradicts indifference; thus
\(s\ge2\). If \(c+s\le m\), a mixer faces a total count of at most
\(m\) with certainty and earns at least \(\pi_m-k>0\); thus
\(c+s\ge m+1\). For two mixers \(i,j\), let \(Z\) be the number of
entrants other than \(i\) and \(j\) and \(\varphi(a):=\pi_{1+a}\),
which is strictly decreasing. The two indifference conditions give
\[
 (p_j-p_i)\,\mathbb E\bigl[\varphi(Z)-\varphi(Z+1)\bigr]=0 ,
\]
so \(p_i=p_j=:p_{c,s}\). By summation by parts
\(G_{c,s}(p):=\mathbb E[\pi_{1+c+\mathrm{Bin}(s-1,p)}]\) is strictly
decreasing in \(p\), with
\(G_{c,s}(0)=\pi_{c+1}>k>\pi_{c+s}=G_{c,s}(1)\), so the root
\(p_{c,s}\in(0,1)\) exists and is unique. Conversely, at such a profile
a certain entrant faces stochastically fewer rivals than a mixer and
has strictly positive payoff, and an outsider who entered would face
stochastically more rivals than a mixer and has strictly negative
payoff. Counting the admissible partitions gives the formula; item 2 is
the case \(m=1\), where \(c=0\). The tie cases follow by the same
argument with weak inequalities.
\end{proof}

\paragraph{Remark (sign of the mixed error in interior regions).}
In the monopoly window the comparison between the mixed and the pure
error has a definite sign in the fast-trading limit (next section). In
the interior regions it does not, at finite \(\Delta\). At
\(\Delta=2^{-4}\), unit parameters and the midpoint cost
\(k=(\pi_m+\pi_{m+1})/2\): for \((N,m)=(3,2)\) the pure and sequential
error is \(0.113943\), the symmetric mixed error (\(c=0,s=3\)) is
\(0.128256\) and the partially mixed error (\(c=1,s=2\)) is
\(0.178547\); for \((N,m)=(4,3)\) the pure error is \(0.086573\) and
the symmetric mixed error (\(c=0,s=4\)) is \(0.086072\), which is
lower. At fixed \(z\in(0,1)\) every sufficiently small \(\Delta\) lies
in the monopoly window, because \(\pi_2(\Delta)=O(\sqrt\Delta)\).

\section{Non-commuting fast-trading limits}\label{sec:mixed-limits}

\paragraph{Theorem (fixed-\(z\) limit of mixed entry).}
Fix \(\nu,\sigma,\Sigma_0>0\), \(z=k/G_{\max}\in(0,1)\) and
\(m\ge2\) mixers. For all sufficiently small \(\Delta\) the economy
lies in the monopoly window uniformly in the pool size, and
\[
 \frac{k-\pi_2(\Delta)}{\pi_1(\Delta)-\pi_2(\Delta)}\le\bigl(1-p_m(k,\Delta)\bigr)^{m-1}\le\frac{k}{\pi_1(\Delta)} .
\]
Consequently
\[
 \lim_{\Delta\downarrow0}p_m(k,\Delta)=1-z^{\frac1{m-1}},
\]
and the normalized lifetime-weighted error of the mixed equilibrium
with \(m\) mixers converges to
\begin{equation}\label{eq:law3-VN}
 V_m(z):=z^{\frac m{m-1}}+\frac m3\,z\bigl(1-z^{\frac1{m-1}}\bigr)
 =\frac m3\,z-\frac{m-3}3\,z^{\frac m{m-1}},\qquad
 V_\infty(z):=\lim_{m\to\infty}V_m(z)=z\Bigl(1-\frac{\ln z}3\Bigr).
\end{equation}
In particular \(V_2(z)=(z^2+2z)/3\) and \(V_3(z)=z\). For \(m=2\), with
\(\varepsilon(\Delta):=\pi_2(\Delta)/G_{\max}=\tfrac{C_2}2\sqrt{2\nu\Delta}\,(1+O(\Delta))\),
\[
 p_2(k,\Delta)=(1-z)+(1-z)\,\varepsilon(\Delta)+O(\Delta),\qquad
 \frac{\bar V_{\mathrm{mix},2}(k,\Delta)}{\Sigma_0}=\frac{z^2+2z}3-\frac{2(1-z^2)}3\,\varepsilon(\Delta)+O(\Delta).
\]

\begin{proof}
Let \(x=(1-p_m)^{m-1}\) be the probability that no other mixer enters.
Indifference reads
\(k=x\,\pi_1+(1-x)\,\mathbb E[\pi_{1+X}\mid X\ge1]\), and
\(0<\pi_{1+j}\le\pi_2\) for \(j\ge1\) gives the sandwich. Since
\(\pi_1\to G_{\max}\) and \(\pi_2\to0\), \(x\to z\). The count \(n\) is
\(\mathrm{Bin}(m,p_m)\), and
\[
 \frac{\bar V_{\mathrm{mix},m}}{\Sigma_0}=(1-p_m)^m+m\,p_m(1-p_m)^{m-1}f_1(q)+\sum_{n=2}^m\binom mn p_m^n(1-p_m)^{m-n}f_n(q).
\]
With \(f_1\to\tfrac13\) and \(0<f_n\le f_2=O(\Delta)\) for \(n\ge2\)
the limit is \(z^{m/(m-1)}+\tfrac m3z(1-z^{1/(m-1)})\). For
\(m\to\infty\), \(z^{1/(m-1)}=1-\ln(1/z)/(m-1)+O(m^{-2})\), the count
converges to a Poisson variable with mean \(\ln(1/z)\), and
\(V_m(z)\to z(1-\tfrac13\ln z)\).
\end{proof}

\paragraph{Proposition (monotonicity and crossovers).}
Let \(\Delta V_m(z):=V_m(z)-\tfrac13\) be the gap to the pure and
sequential limit.
\begin{enumerate}
\item For every \(m\ge2\) and \(z\in(0,1)\),
 \[
  V_m'(z)=\frac m3\Bigl(1-\frac{m-3}{m-1}\,z^{\frac1{m-1}}\Bigr)>\frac23,\qquad
  V_\infty'(z)=\frac{2-\ln z}3>\frac23 .
 \]
 Since \(V_m(0)=0\) and \(V_m(1)=1\), there is a unique
 \(z^*(m)\in(0,1)\) with \(V_m(z^*(m))=\tfrac13\); the gap is negative
 on \((0,z^*(m))\) and positive on \((z^*(m),1)\), and it ranges over
 \((-\tfrac13,+\tfrac23)\) for every \(m\in\{2,3,\dots,\infty\}\).
\item \(V_m(z)\) is strictly increasing in \(m\) at every fixed
 \(z\in(0,1)\), and \(z^*(m)\) is strictly decreasing in \(m\).
\item The crossovers are
 \[
 \begin{gathered}
  z^*(2)=\sqrt2-1=0.4142135623730950\ldots,\qquad z^*(3)=\frac13,\\
  z^*(\infty)=-\frac1{W_{-1}(-e^{-3})}=0.2219636840630690\ldots,
 \end{gathered}
 \]
 where \(W_{-1}\) is the lower real branch of the Lambert function.
\end{enumerate}

\begin{proof}
Item 1 is a direct differentiation; the bound holds because
\(\tfrac{m-3}{m-1}z^{1/(m-1)}<\tfrac{m-3}{m-1}\) for \(m\ge3\) and the
bracket exceeds \(1\) for \(m=2\). For item 2 put
\(t=1/(m-1)\in(0,1]\), \(a=\ln(1/z)>0\) and \(u=at\). Then
\[
 \frac{V_m(z)}z=\frac13+\frac23e^{-at}+\frac{1-e^{-at}}{3t},\qquad
 3t^2\frac{d}{dt}\Bigl(\frac{V_m(z)}z\Bigr)=e^{-u}\bigl(1+u-e^u\bigr)-2ut\,e^{-u}<0 ,
\]
because \(e^u>1+u\). Since \(t\) decreases in \(m\), \(V_m(z)\)
increases in \(m\). For item 3, \(V_2(z)=\tfrac13\) reads
\(z^2+2z=1\); \(V_3(z)=z\); and \(z(3-\ln z)=1\) with \(w=3-\ln z>3\)
gives \((-w)e^{-w}=-e^{-3}\).
\end{proof}

\begin{center}
\begin{tabular}{rrrrrrrr}
\hline
\(m\) & \(z^*(m)\) & \(V_m(0.1)\) & \(V_m(0.5)\) & \(V_m(0.9)\) & \(\Delta V_m(0.25)\) & \(\Delta V_m(0.5)\) & \(\Delta V_m(0.75)\)\\
\hline
2 & 0.414214 & 0.070000 & 0.416667 & 0.870000 & \(-0.145833\) & \(+0.083333\) & \(+0.354167\)\\
3 & 0.333333 & 0.100000 & 0.500000 & 0.900000 & \(-0.083333\) & \(+0.166667\) & \(+0.416667\)\\
4 & 0.300267 & 0.117861 & 0.534383 & 0.910353 & \(-0.052497\) & \(+0.201050\) & \(+0.439527\)\\
5 & 0.282315 & 0.129177 & 0.553035 & 0.915598 & \(-0.034518\) & \(+0.219701\) & \(+0.451364\)\\
10 & 0.250053 & 0.152672 & 0.586480 & 0.924441 & \(-0.000059\) & \(+0.253146\) & \(+0.471720\)\\
20 & 0.235532 & 0.164675 & 0.601501 & 0.928203 & \(+0.016350\) & \(+0.268168\) & \(+0.480532\)\\
50 & 0.227282 & 0.171917 & 0.610029 & 0.930285 & \(+0.025923\) & \(+0.276696\) & \(+0.485450\)\\
100 & 0.224605 & 0.174334 & 0.612795 & 0.930953 & \(+0.029069\) & \(+0.279462\) & \(+0.487032\)\\
\(\infty\) & 0.221964 & 0.176753 & 0.615525 & 0.931608 & \(+0.032191\) & \(+0.282191\) & \(+0.488587\)\\
\hline
\end{tabular}
\end{center}

\paragraph{Corollary (the limits do not commute).}
Let \(V(k,\Delta)\) be the equilibrium normalized lifetime-weighted
error under observable entry with a pool of \(N\ge2\).
\begin{enumerate}
\item Under pure Nash or sequential entry,
 \(\lim_{k\downarrow0}\lim_{\Delta\downarrow0}V=\tfrac13\) and
 \(\lim_{\Delta\downarrow0}\lim_{k\downarrow0}V=0\). The discontinuity
 is the jump of size \(\tfrac13\) across \(k=\pi_2(\Delta)\). With a
 pool of one the two limits agree at \(\tfrac13\).
\item Under symmetric or subset mixing both iterated limits are \(0\),
 with the convention \(p_m=1\) when \(k\le\pi_m(\Delta)\), where no
 interior mixing probability exists. Taking \(\Delta\downarrow0\) at
 fixed \(z\in(0,1)\) leaves the non-vanishing value
 \(V_m(z)\in(0,1)\), which sweeps \((0,1)\) as \(z\) varies. Along the
 joint limit \(k\downarrow0\), \(\Delta=o(k^2)\) the mixed error tends
 to \(0\) uniformly in \(2\le m\le N\) and in \(N\), by the uniform
 bound of Theorem DR4(c).
\item The set of limiting errors of observable-entry Nash equilibria at
 fixed \(z\in(0,1)\) and pool size \(N\) is
 \[
  \mathcal V_N^{\mathrm{NE}}(z)=\bigl\{\tfrac13\bigr\}\cup\bigl\{V_m(z):m=2,\dots,N\bigr\}.
 \]
\end{enumerate}
Symmetric mixing gives a strictly lower limiting error than pure or
sequential entry if and only if \(z<z^*(N)\), and a strictly higher one
if and only if \(z>z^*(N)\). Larger pools raise the mixed error at
every fixed \(z\).

\paragraph{Theorem (joint-scaling phases).}
Let \(k\downarrow0\) and \(\Delta\downarrow0\) along
\(\Delta=c\,k^\alpha\), equivalently \(k=\tilde c\,\Delta^\beta\) with
\(\beta=1/\alpha\) and \(\tilde c=c^{-1/\alpha}\), and put
\(c_\Delta^*(n):=1/c_{\pi,n}^2=n^2/(C_n^2\sigma^2\Sigma_0)\) for
\(n\ge2\). Write \(n^*\) for the pure and sequential count and \(V\)
for the corresponding error; for the symmetric mixed equilibrium of the
whole pool write \(p_N\) and \(V^{\mathrm{mix}}\).
\begin{enumerate}
\item \(\alpha>2\), that is \(\Delta=o(k^2)\). Then \(n^*=1\)
 eventually and \(V\to\tfrac13\), while
 \(V^{\mathrm{mix}}\sim Nk/(3G_{\max})=\Theta(k)\to0\).
\item \(\alpha=2\) and \(0<c<c_\Delta^*(2)\), that is
 \(\tilde c>c_{\pi,2}\). Then \(n^*=1\) eventually and
 \(V\to\tfrac13\), while
 \(V^{\mathrm{mix}}\sim N(\tilde c-c_{\pi,N})\sqrt\Delta/(3G_{\max})=\Theta(\sqrt\Delta)\);
 for \(N=2\),
 \(1-p_2\sim(\tilde c-c_{\pi,2})\sqrt\Delta/G_{\max}\).
\item \(\alpha=2\) and \(c=c_\Delta^*(2)\) (knife edge). Because
 \(a_2<0\),
 \(k-\pi_2\sim-a_2\,c_{\pi,2}\,\nu\,\Delta^{3/2}>0\), so \(n^*=1\) and
 \(V\to\tfrac13\). For \(N=2\),
 \(1-p_2=\Theta(\Delta^{3/2})=\Theta(k^3)\) and
 \(V^{\mathrm{mix}}\sim f_2(q)=\nu\,c_\Delta^*(2)\,k^2/(1-\bar r_2)=\Theta(\Delta)\);
 for \(N\ge3\), \(p_N<1\) and
 \(V^{\mathrm{mix}}\sim N(c_{\pi,2}-c_{\pi,N})\sqrt\Delta/(3G_{\max})\).
\item \(\alpha=2\) and \(c_\Delta^*(2)<c<c_\Delta^*(N)\) (\(N\ge3\)).
 Then \(n^*\ge2\) eventually and \(V=f_{n^*}(q)=\Theta(\Delta)\),
 while the mixed equilibrium remains interior and
 \(V^{\mathrm{mix}}\sim N(\tilde c-c_{\pi,N})\sqrt\Delta/(3G_{\max})=\Theta(\sqrt\Delta)\),
 a strictly slower rate.
\item \(\alpha=2\) and \(c>c_\Delta^*(N)\). Then \(n^*=N\) and
 \(p_N=1\) eventually, and
 \(V=V^{\mathrm{mix}}=f_N(q)\sim\nu\Delta/(1-\bar r_N)\).
\item \(0<\alpha<2\), that is \(k=o(\sqrt\Delta)\). For finite \(N\),
 \(n^*=N\), \(p_N=1\) and \(V=f_N(q)=\Theta(\Delta)=\Theta(k^\alpha)\).
 For an infinite pool under pure entry,
 \(n^*\sim(\sigma\sqrt{\Sigma_0}/\tilde c)^{2/3}\Delta^{(1-2\beta)/3}\to\infty\) and
 \(V\sim\nu\Delta\).
\end{enumerate}

\begin{proof}
All items follow from the expansions of the fast-trading corollary and
the limit theorem above:
\(\pi_n(\Delta)=c_{\pi,n}\sqrt\Delta(1+a_n\nu\Delta+\cdots)\) decides
on which side of each threshold \(k\) lies, the sandwich for
\((1-p_N)^{N-1}\) gives the mixing probability, and
\(V^{\mathrm{mix}}=(1-p_N)^N+Np_N(1-p_N)^{N-1}f_1+O(f_2)\) gives the
error. At the knife edge the leading terms of \(k-\pi_2\) cancel and
the sign is decided by \(a_2=-5.1889167\); at unit parameters
\(k-\pi_2\sim4.7650058\,\Delta^{3/2}\), so \(1-p_2\) is of order
\(\Delta^{3/2}\) and the mixed error is dominated by the duopoly term
\(p_2^2f_2(q)\). For the infinite pool the count and the
error are given, with explicit bounds, by
Theorem~\ref{uj:six} and the corollary following it.
\end{proof}

\subsection{Rent bounds uniform in the number of insiders and the clock}\label{sec:law3-uniform}

For \(n\ge2\) let \(r=r_n^*(q)\) and define
\[
 R_n(q):=\frac{\sqrt{n\,r(1-r)}}{1-q\sqrt r},\qquad\text{so that}\qquad
 \pi_n(\Delta)=\sigma\sqrt{\Sigma_0\Delta}\;q\;n^{-3/2}R_n(q).
\]
We use that \(g_n'>0\) at the root, that \(r_n^*(q)\) increases in \(q\)
from \(1/(n+1)\) to \(\bar r_n<1\), and that \(\pi_n\) decreases strictly
in \(n\).

\paragraph{The two endpoints.}
\begin{lemma}[monotonicity in $q$]\label{uj:monq}
For each $n\ge2$, $R_n$ is strictly increasing on $[0,1]$ and $R_n(0)=n/(n+1)$.
\end{lemma}
\begin{proof}
With $r'(q)=1/g_n'(r)$,
\[
 \frac{d}{dq}\ln R_n=\frac{1-2r+qr^{3/2}}{2r(1-r)(1-q\sqrt r)\,g_n'(r)}+\frac{\sqrt r}{1-q\sqrt r}.
\]
By \eqref{eq:law3-root}, $qr^{3/2}=((n+1)r-1)/(1+(n-1)r)$, hence
$1-2r+qr^{3/2}=2(n-1)r(1-r)/(1+(n-1)r)>0$. Both terms are positive.
The value at $0$ is $\sqrt{n\cdot\frac1{n+1}\cdot\frac n{n+1}}$.
\end{proof}

\begin{lemma}[the endpoint $q=1$]\label{uj:end}
Let $s_n=\sqrt{\bar r_n}$. Then $s_n$ is the unique root in $(0,1)$ of
\begin{equation}\label{uj:h}
 h_n(s):=(n-1)(s^4+s^3)+ns^2-s-1=0,
\end{equation}
it decreases strictly in $n$, $s_n<n^{-1/2}$ for $n\ge3$, and
\begin{equation}\label{uj:Rs}
 R_n(1)=\rho(s_n),\qquad \rho(s):=(1+s)\sqrt{\frac{1+s^3}{1-s^3}} .
\end{equation}
Consequently $R_n(1)$ decreases strictly in $n$, with limit $1$.
\end{lemma}
\begin{proof}
At $q=1$, \eqref{eq:law3-root} reads $(n-1)s^5+s^3-(n+1)s^2+1=0$, and the left side
equals $(s-1)h_n(s)$. Since $h_n$ is convex on $[0,\infty)$ with $h_n(0)=-1$ and
$h_n(1)=3n-4>0$, it has one root in $(0,1)$. As $\partial h_n/\partial n=s^4+s^3+s^2>0$,
that root decreases in $n$. Next $h_n(n^{-1/2})=n^{-2}(n-1-\sqrt n)>0$ for $n\ge3$.
Equation \eqref{uj:h} says $(n-1)s^2(1+s+s^2)=1+s-s^2$, so
\[
 ns^2=\frac{(1+s)(1+s^3)}{1+s+s^2}.
\]
Inserting this in $R_n(1)^2=ns^2(1+s)/(1-s)$ and using
$(1-s)(1+s+s^2)=1-s^3$ gives \eqref{uj:Rs}. The function $\rho$ increases on
$(0,1)$, $\rho(0)=1$, and $s_n\to0$.
\end{proof}

\paragraph{The uniform bound.}
Here \(\rho(s_2)/\sqrt2=C_2=1.8366090637847936\ldots\), the duopoly constant.
\begin{theorem}[uniform in $(n,q)$]\label{uj:main}
For all $n\ge2$ and all $\Delta>0$,
\begin{equation}\label{uj:sharp}
 \frac{n}{n+1}<R_n(q)<\rho(s_n),
\end{equation}
and therefore
\begin{equation}\label{uj:two}
 c_{\rm lo}\;\sigma\sqrt{\Sigma_0\Delta}\,q\,n^{-3/2}<\pi_n(\Delta)<
 c_{\rm hi}\;\sigma\sqrt{\Sigma_0\Delta}\,q\,n^{-3/2},
\end{equation}
\[
 c_{\rm lo}=\tfrac23,\qquad c_{\rm hi}=\sqrt2\,C_2=2.59735\ldots
\]
Both constants are best possible: they are the limits of $R_2(q)$ as
$q\downarrow0$ and $q\uparrow1$. Moreover, with $a:=2C_2-\sqrt2=2.25900\ldots$,
\begin{equation}\label{uj:rate}
 -\frac1{n+1}<R_n(q)-1<\frac{a}{\sqrt n}.
\end{equation}
\end{theorem}
\begin{proof}
\eqref{uj:sharp} is Lemma~\ref{uj:monq} together with Lemma~\ref{uj:end}. Then
$n/(n+1)\ge2/3$ and $\rho(s_n)\le\rho(s_2)$ give \eqref{uj:two} and sharpness.
For \eqref{uj:rate} only the upper side needs an argument. For $n=2$,
$\rho(s_2)=1+a/\sqrt2$. The function $x\mapsto\sqrt{(1+x)/(1-x)}$ is convex and
increasing on $[0,1)$, so $G(s):=\sqrt{(1+s^3)/(1-s^3)}$ is convex with $G(0)=1$.
Hence $(\rho(s)-1)/s=(G(s)-1)/s+G(s)$ is increasing. For $n\ge3$,
$\rho(s_n)<\rho(n^{-1/2})$ and
$\sqrt n\,(\rho(n^{-1/2})-1)\le\sqrt3\,(\rho(3^{-1/2})-1)<1.6<a$.
\end{proof}

\begin{remark}[the factor $q$ cannot be dropped from the lower bound]
No $c>0$ satisfies $\pi_n(\Delta)\ge c\,n^{-3/2}\sqrt\Delta$ for all $q\in(0,1)$:
by \eqref{uj:two} the ratio $\pi_n n^{3/2}/\sqrt\Delta$ is of exact order $q$, which
tends to $0$ as $\Delta\to\infty$. The upper bound remains true without $q$.
On any range $\Delta\le\Delta_1$ the lower constant without $q$ is
$\tfrac23e^{-\nu\Delta_1}$. The case $n=1$ is genuinely excluded:
$\pi_1(\Delta)$ has a positive finite limit as $\Delta\downarrow0$.
\end{remark}

\paragraph{The unlimited pool.}
Let the pool be unlimited, entry pure (or sequential), an indifferent insider
entering: $n^*=\max\{n:\pi_n(\Delta)\ge k\}$, which is well defined by rent
descent. Put
\[
 K:=\frac{k}{\sigma\sqrt{\Sigma_0\Delta}\,q},\qquad x:=K^{-2/3}.
\]
\begin{theorem}[non-asymptotic count and error]\label{uj:six}
If $x\ge4$ (that is, $K\le1/8$), then
\begin{equation}\label{uj:count}
 x-2<n^*\le x+\frac{2\sqrt2\,a}{3}\sqrt x,
\end{equation}
and the price error $V=f_{n^*}(q)=(1-q)/(1-q\,r_{n^*}^*(q))$ satisfies
\begin{equation}\label{uj:V}
 \nu\Delta\Bigl(1-\frac{\nu\Delta}2\Bigr)\le V\le\nu\Delta\,\frac{n^*}{n^*-1}.
\end{equation}
\end{theorem}
The bounds of Theorems~\ref{uj:main} and~\ref{uj:six} are formalized in
the Lean module \texttt{UniformScalingCore}
(Section~\ref{lean:sec:standalone}).
\begin{proof}
The condition $\pi_n\ge k$ reads $R_n(q)\,n^{-3/2}\ge K$. Since
$R_2(q)>2/3$ and $(2/3)2^{-3/2}>1/8$, $n^*\ge2$. From $\pi_{n^*+1}<k$ and
\eqref{uj:sharp},
\[
 \frac{n^*+1}{n^*+2}(n^*+1)^{-3/2}<K,\quad\text{so}\quad
 x^{3/2}<(n^*+2)(n^*+1)^{1/2}\le(n^*+2)^{3/2},
\]
which is the left side of \eqref{uj:count}. From $\pi_{n^*}\ge k$ and \eqref{uj:rate},
$n^{*3/2}\le(1+a/\sqrt{n^*})\,x^{3/2}$. As $(1+u)^{2/3}\le1+2u/3$,
$n^*\le x+\frac{2a}{3}\,x/\sqrt{n^*}$. For $x\ge4$ we have $n^*>x-2\ge x/2$,
which gives the right side. For \eqref{uj:V}: $0<r_{n^*}^*(q)<1$ gives
$V\ge1-q\ge\nu\Delta(1-\nu\Delta/2)$. If $n^*\ge3$ then
$r_{n^*}^*(q)<\bar r_{n^*}<1/n^*$ by Lemma~\ref{uj:end}, and $1-q\le\nu\Delta$
gives the upper bound. Finally $x\ge4$ forces $n^*\ge3$, since $n^*>x-2\ge2$.
\end{proof}

\begin{corollary}[the phase $0<\alpha<2$]
Let $k=\tilde c\,\Delta^\beta$ with $\tilde c>0$ and $\beta=1/\alpha>1/2$. Then as
$\Delta\downarrow0$,
\[
 n^*\sim\Bigl(\frac{\sigma\sqrt{\Sigma_0}}{\tilde c}\Bigr)^{2/3}\Delta^{(1-2\beta)/3}\to\infty,
 \qquad V\sim\nu\Delta .
\]
An explicit range on which Theorem~\ref{uj:six} applies is
\[
 \Delta\le\min\Bigl\{\frac1\nu,\ \Bigl(\frac{\sigma\sqrt{\Sigma_0}}{8e\,\tilde c}\Bigr)^{1/(\beta-1/2)}\Bigr\}.
\]
\end{corollary}
\begin{proof}
On that range $1/q\le e$, so $K=\tilde c\,\Delta^{\beta-1/2}/(\sigma\sqrt{\Sigma_0}\,q)\le1/8$.
Now $x\to\infty$ and $q\to1$; apply \eqref{uj:count} and \eqref{uj:V}.
\end{proof}

\begin{corollary}[finite pool]
For a pool of $N\ge2$, if $K\le\frac{N}{N+1}N^{-3/2}$ then $\pi_N>k$, so
$n^*=N$ and $p_N=1$, and
$1-q\le V=V^{\rm mix}=f_N(q)\le(1-q)/(1-\bar r_2)$. Hence $V=\Theta(\Delta)$ with
explicit constants, and $V\sim\nu\Delta/(1-\bar r_N)$ as $\Delta\downarrow0$.
\end{corollary}
\begin{proof}
Theorem~\ref{uj:main} gives $\pi_N>k$. Use $0<r_N^*(q)<\bar r_N\le\bar r_2$ and
continuity of $r_N^*$ at $q=1$.
\end{proof}

\begin{remark}[ties]
If $\pi_{n^*}=k$ then $n^*-1$ is also a pure equilibrium count. The two
asymptotic statements are unchanged, and \eqref{uj:count} holds after subtracting
one from its left side.
\end{remark}

\paragraph{Remark (position relative to Holden and Subrahmanyam).}
In their finite-horizon linear auction equilibria, \citet{holdensubrahmanyam1992} show that with a fixed number
\(N\ge2\) of identically informed traders, information is revealed
almost immediately as the interval between auctions shrinks. In the
present notation this is the statement \(f_n(q)=O(\Delta)\) for fixed
\(n\ge2\), and it is an input here, not a result: the rate constant
\(1/(1-\bar r_n)\) and the uniform bound \(f_n\le2.130\,\nu\Delta\) are
its quantitative form in the exponential-lifetime economy. Their
analysis takes the number of informed traders as given. What this
section adds is the entry stage: with a cost \(k\) and observable
counts, the fast-trading limit of the price error is \(\tfrac13\) under
pure and sequential entry (one insider, because the second insider's
rent is \(O(\sqrt\Delta)\)), it is \(V_m(z)\) under mixing, and under
pure or sequential entry it is \(0\) once the cost eventually falls
below the duopoly rent \(\pi_2(\Delta)\sim c_{\pi,2}\sqrt\Delta\). The
conclusion ``competition among insiders makes prices efficient as
trading becomes continuous'' therefore holds along paths with
\(k=o(\sqrt\Delta)\), and more generally with
\(\limsup k/\sqrt\Delta<c_{\pi,2}\), and fails along paths with
\(\Delta=o(k^2)\) under pure or sequential entry. \citet{fosterviswanathan1993} contain
the one-period entry count with observable entry and the vanishing of
fixed-\(N\) profits as the number of auctions grows; they give no bound
uniform in \(N\) at a finite clock. \citet{kyle1989} analyzes costly information acquisition in a single-period market with strategic demand schedules and linear equilibria. Here entrants submit market orders repeatedly after the count becomes public.

A targeted literature search for the bounds of
Section~\ref{sec:law3-uniform} found the model and the qualitative
statements recalled above in \citet{holdensubrahmanyam1992} and
\citet{fosterviswanathan1993}. It found no earlier statement of the
two-sided bound \eqref{uj:two} with constants valid for every \(n\ge2\)
and every \(\Delta>0\), of the reduction of the endpoint \(q=1\) to the
quartic \eqref{uj:h}, or of the rate \eqref{uj:rate}. To our knowledge
these three statements are new. The fact that the rent of identically
informed insiders vanishes as trading becomes frequent is not claimed.

\section{The strategic floor and slow trading}\label{sec:law3-floor}

Let \(G\ge0\) be aggregate expected trading profit on a lot before
research costs, \(\bar L=\operatorname{E}L=1/\nu\) (the mean lot lifetime), and \(\tilde r=G^2/(\sigma^2\Sigma_0\bar L)\).
Measure trading intensity by the energy of the unpredictable component
of informed flow in noise units. In batches this is
\[
 e= \sum_{j\ge1}q^j E[m_j^2],\qquad
 m_j=(X_j-E[X_j\mid\mathcal F_{j-1}])/(\sigma\sqrt\Delta),
\]
where \(\mathcal F\) is public flow history. In continuous time use
\(dY_t=b_t\,dt+dW_t\) in noise units with independent Brownian noise,
\(m_t=b_t-E[b_t\mid\mathcal F_t]\) and
\(e=E\int_0^L m_t^2dt\). Assume nonanticipative orders, independent
lifetime, square integrability on compact horizons, and the usual
innovation representation of the observation filtration (the
compensated observation is Brownian and represents its martingales).
The price is the conditional mean before announcement. For discovery
rate \(\Lambda^*\), write \(M^*=\Lambda^*e\).

\paragraph{Theorem J3 (strategic floor).}
For either clock and any value distribution of finite positive variance
\(\Sigma_0\), every admissible profile satisfies \(\tilde r\le1/2\) (by
Lemma M in batches, since \(G\le G_\Delta<G_{\max}\) and
\(G_{\max}^2=\tfrac12\sigma^2\Sigma_0\bar L\), and by its continuous-time
limit \(G\le G_{\max}\) below) and
\[
 e\ge\Psi^*(G)\ge-\ln(1-\tilde r)\ge\tilde r ,
\]
where \(\Psi^*(G)\) is defined for each clock as the minimum value of
the corresponding variational problem below. Put \(S_0=\Sigma_0\). In
batches,
\[
 \Psi^*(G):=\min\Bigl\{\sum_{j\ge1}q^j\,\frac{h_j}{S_j}:\ 
 S_j=S_{j-1}-h_j,\ 
 G\le\sigma\sqrt\Delta\sum_{j\ge1}q^j\sqrt{\frac{h_j S_j}{S_{j-1}}}\Bigr\}.
\]
In continuous time, with \(w(t)=e^{-\nu t}\),
\[
 \Psi^*(G):=\min\Bigl\{\int_0^\infty w(t)\,\frac{h(t)}{S(t)}\,dt:\ 
 S(t)=\Sigma_0-\int_0^t h(u)\,du,\ 
 G\le\sigma\int_0^\infty w(t)\sqrt{h(t)}\,dt\Bigr\}.
\]
In both formulas the minimization runs over \(h\ge0\) with \(S\ge0\),
with zero cost for \(0/0\) and infinite cost for positive numerator
over zero. Both variational bounds are sharp over value laws and
schedules: finite minima are attained and realized by linear Gaussian
schedules with deterministic coefficients. In continuous time
\(\Psi^*(G_{\max})=2\).

\begin{proof}
Take \(S\) to be unconditional residual variance along the surviving
path. In batches the increments \(h_j\) are those of Lemma M.
Since \(X_j-E[X_j\mid\mathcal F_{j-1}]=\sigma\sqrt\Delta\,m_j\) and
\(v-p_j\) is orthogonal to \(\mathcal F_j\), orthogonality gives
\(E[X_j(v-p_j)]=\sigma\sqrt\Delta\,E[(v-p_j)m_j]=E[u_j(p_j-p_{j-1})]\).
For a general nonlinear filter this identity alone need not give
\(h_j/S_j\). Instead use the projection of the price increment onto
the noise and the residual value. Set
\(a_j=E[u_j(p_j-p_{j-1})]/(\sigma\sqrt\Delta)\), so that
\(G=\sigma\sqrt\Delta\sum_{j\ge1}q^j a_j\); individual terms \(a_j\)
may have either sign.
The two unit vectors \(u_j/(\sigma\sqrt\Delta)\) and
\((v-p_j)/\sqrt{S_j}\) (when \(S_j>0\); if \(S_j=0\) then \(a_j=0\))
are in general correlated, with inner product
\(-a_j/\sqrt{S_j}\). Projecting \(m_j\), which is orthogonal to the
noise, onto the residual after removing its noise component gives
\[
 E m_j^2\ge a_j^2/(S_j-a_j^2),
\]
where \(S_j-a_j^2>0\) whenever \(S_j>0\), because projection of
\(p_j-p_{j-1}\) onto the orthogonal incoming gap and noise gives
\(a_j^2\le h_j S_j/S_{j-1}\) and \(h_j=S_{j-1}-S_j<S_{j-1}\).

Choose a synthetic drop \(h'_j\) recursively, starting at
\(S'_0=\Sigma_0\), by setting \(h'_j=0\) when \(a_j\le0\) and otherwise
taking the smaller root of \(a_j^2=h'_j(1-h'_j/S'_{j-1})\). Inductively
\(S'_{j-1}\ge S_{j-1}\) implies \(h'_j\le h_j\) (trivially if
\(a_j\le0\), and by continuity on \([0,\min(h_j,S'_{j-1}/2)]\) if
\(a_j>0\)), so \(S'_j\ge S_j\). When \(a_j>0\),
\(S'_j-a_j^2=(S'_j)^2/S'_{j-1}\) gives
\(E m_j^2\ge a_j^2/(S'_j-a_j^2)=h'_j/S'_j\) and
\(a_j=\sqrt{h'_j S'_j/S'_{j-1}}\); when \(a_j\le0\),
\(E m_j^2\ge0=h'_j/S'_j\) and \(a_j\le0=\sqrt{h'_j S'_j/S'_{j-1}}\).
Summing against \(q^j\) proves feasibility and the cost bound for the
batch constraint.

In continuous time write \(dp_t=K_t(dY_t-E[b_t\mid\mathcal F_t]dt)\).
Because \(v\) is independent of the noise Brownian motion \(W\), \(W\)
remains a Brownian motion in \(\sigma(v)\vee\mathcal F_t\), so testing
against stochastic integrals of bounded public predictable processes
gives \(K_t=E[(v-p_t)m_t\mid\mathcal F_t]\): the Brownian integral has
zero covariance with the initially drawn value, and the drift
contributes the conditional covariance. Thus
\(h=-S'=E K_t^2\). Conditional Cauchy--Schwarz alone does not bound
\(E K_t^2\) by the product of unconditional moments. Use instead
\(\widehat h(t)=(E K_t)^2\le h(t)\), so \(\widehat S(t)\) in the synthetic schedule dominates the actual
variance. Unconditional Cauchy--Schwarz gives
\(E m_t^2\ge \widehat h(t)/S(t)\ge\widehat h(t)/\widehat S(t)\). The expected profit rate is
\(\sigma E K_t\le\sigma\sqrt{\widehat h(t)}\), proving feasibility (and
\(G\le\sigma(\int_0^\infty w^2)^{1/2}(\int_0^\infty\widehat h)^{1/2}\le G_{\max}\),
so \(\tilde r\le1/2\)).

For either synthetic schedule, integrating the logarithmic decline of
\(S\) up to announcement gives expected log decline at most the
objective, since \(x-1\ge\ln x\) for \(x=S_{j-1}/S_j\). Jensen bounds
this decline below by \(-\ln(E S(L-)/\Sigma_0)\).
The expected variance drop is the survival-weighted integral or sum
of \(h\). Cauchy--Schwarz in the profit constraint bounds it below by
\(G^2/(\sigma^2\bar L)\), since \(\Delta q/(1-q)\le\bar L\).
This gives both logarithmic inequalities.

For existence in batches take a coordinatewise convergent subsequence
of a minimizing sequence. Geometric tails give continuity of the profit
sum and Fatou gives lower semicontinuity of cost. In continuous time
take a weakly convergent subsequence of \(a=\sqrt h\) in the positive
\(L^2\) ball of radius \(\sqrt{\Sigma_0}\). Profit is weakly continuous.
By integration by parts or Tonelli the cost equals
\(\int_0^\infty \nu w\ln(\Sigma_0/S)\,dt\).
Weak lower semicontinuity of each truncated squared norm and Fatou
give the result. Scaling down \(a\) continuously to first equality
preserves feasibility at that point and weakly lowers cost.
For a Gaussian value use
\(m_j=\sqrt{h_j/(S_{j-1}S_j)}(v-p_{j-1})\)
or \(b_t=\sqrt{h(t)}(v-p_t)/S(t)\).
Gaussian projection gives precisely the prescribed variances and costs:
in continuous time the inverse variance grows at rate \(h/S^2\),
by adding back the predictable price drift to obtain a deterministic
linear observation of \(v\). In batches covariation with noise gives
profit \(\sigma\sqrt\Delta\sqrt{h_j S_j/S_{j-1}}\).
Finally \(\int w^2=\bar L/2\), so continuous maximal profit forces
\(h=2\nu\Sigma_0 e^{-2\nu t}\) by equality in Cauchy--Schwarz.
Its cost is \(2\).
\end{proof}

\paragraph{Equilibrium consequences.}
In the continuous Gaussian monopoly, the maximizing schedule above
is an equilibrium; it is the constant-value case of the random-deadline
equilibrium of \citet{caldenteystacchetti2010}. The price rule is \(dp_t=K_t\,dY_t\) with
\(K_t=K_0w(t)\), \(K_0=\sqrt{2\nu\Sigma_0}\). Against this rule,
It\^o's formula for the squared gap gives for every finite \(U\)
\[
 \sigma E\int_0^U w(t)b_t(v-p_t)\,dt
 =\frac{\sigma}{2K_0}\left(\Sigma_0+\int_0^U K_t^2dt-E(v-p_U)^2\right).
\]
The right side is bounded by \(G_{\max}\) and tends to it under
the proposed schedule. Thus for convergent expected gains the
insider cannot improve, and active exclusive discovery in this
equilibrium gives \(M^*=2\Lambda^*\).
For the linear equilibrium of Theorem U,
\[
 e_n(\Delta)=\frac q{1-q}\frac{1-r_n^*}{r_n^*}\ge e_1(\Delta)
 =2-O(\nu\Delta).
\]
This follows by dividing the aggregate order variance by the noise
variance and applying root ordering and the monopoly expansion.
At \(q=0.9,0.5\), \(e_1\) is respectively \(1.50,0.61\) to two
decimals. In the observable monopoly window \(M^*=\Lambda^*e_1\).
With no informed trading \(M^*=0\). Positive research rent alone
does not impose a maximizing schedule. The general bound depends on
realized profit and applies also with heterogeneous costs or imitation.

\paragraph{Theorem SL (slow trading).}
Fix \(\Delta>0\), allow an unlimited pool, and put \(k=c\bar L\),
\(\Gamma_\Delta=q\sigma\sqrt{\Sigma_0\Delta}\) and
\(N^*=\max\{n:\pi_n\ge k\}\). Suppose the discoverer receives the
gross trading rent \(v_R=\pi_{N^*}\) without paying a separate copying
cost. Parameterize the marginal cost of discovering new lots at rate
\(\Lambda\ge0\) by the reduced-form isoelastic search-and-congestion
schedule \(\kappa_R(\Lambda)=\psi(c)\,\phi(\Lambda/F(c))\), where
\(\psi(c)=A_0 c^\theta\) scales direct unit search cost with the
per-period processing cost \(c\), \(F(c)=F_0 c^{-\zeta}\) scales the
searchable fact frontier, and \(\phi(x)=B x^\eta\) captures convex
congestion across researchers, with constants \(A_0,B,F_0,\eta>0\) and
scaling exponents \(\theta,\zeta\in\mathbb R\) (\(\theta,\zeta\ge0\)
when cheaper processing weakly lowers search cost and enlarges the
frontier):
\[
 \kappa_R(\Lambda)=A_0 B c^\theta
 \left(\frac{\Lambda}{F_0 c^{-\zeta}}\right)^\eta,\qquad
 \gamma_R:=\zeta+\frac{\theta-1}{\eta},\qquad
 \Lambda_0:=F_0\Bigl(\frac{\bar L}{A_0 B}\Bigr)^{1/\eta}.
\]
With free research entry \(\kappa_R(\Lambda^*)=v_R\), as \(c\downarrow0\),
\[
 N^*=(\Gamma_\Delta/k)^{2/3}(1+O(c^{1/3})),\qquad
 k\le v_R\le k(1+O(1/N^*)),
\]
\[
 M^*=\Lambda_0\frac q{1-q}(\Gamma_\Delta/\bar L)^{2/3}
 c^{-(\gamma_R+2/3)}(1+O(c^{1/3})).
\]
Thus the mass stays bounded away from zero exactly for
\(\gamma_R\ge-2/3\) under this gross-rent convention.

\begin{proof}
Set \(x=n^{-1/2}\), \(r=x^2 y\). The root equation becomes
\((1+x^2)y-1=q x^3 y^{3/2}(1+(1-x^2)y)\).
At \((0,1)\) the derivative of the left minus right side in \(y\)
is one. The analytic solution has \(y=1-x^2+O(x^3)\) and gives
the unique admissible root for small positive \(x\). Hence
\(\pi_n=\Gamma_\Delta n^{-3/2}(1+q n^{-1/2}+O(n^{-1}))\).
The parenthesis is analytic in \(x\), so its change in one step is
\(O(n^{-3/2})\) and \(\pi_n/\pi_{n+1}=1+3/(2n)+O(n^{-3/2})\).
Rent descent implies \(N^*\to\infty\). Sandwiching \(k\) between
adjacent rents gives the stated relative error for \(v_R\), then
inverting the expansion gives the count. Solving the research equation
yields
\(\Lambda^*=F_0 c^{-\zeta}(v_R/(A_0 B c^\theta))^{1/\eta}
=\Lambda_0 c^{-\gamma_R}(1+O(c^{2/3}))\).
Multiplication by \(e_{N^*}=q(N^*+O(1))/(1-q)\) proves the formula.
\end{proof}

\paragraph{Ties and imitation.}
If the discoverer also pays \(k\), its net rent is instead
\(0\le\pi_{N^*}-k=O(c^{5/3})\). At \(k=\pi_N\) it vanishes under
maximal entry, so research and mass vanish along these ties.
Selecting \(N-1\) gives net rent asymptotic to \(3k/(2N)\) by the
same ratio calculation. If imitation is excluded for at least one
auction and the first price uses the monopoly impact of a one-auction
game, the discoverer can trade once and stop, earning at least
\(\Gamma_\Delta/2-k\) net by Gaussian projection. With that guarantee and
\(e\ge e_1\), the research equation bounds mass away from zero for
\(\zeta+\theta/\eta\ge0\). In the fast monopoly window the same
conclusion holds since gross rent tends to \(G_{\max}>0\) and
\(e_1\to2\).

\paragraph{Remark (existence of the entry stage beyond the symmetric case).}
For every finite pool a pure entry equilibrium exists whenever profits
have the single-index form \(\pi_i(\mathcal N)=H_i(\Psi(\mathcal N))\)
with \(\Psi\) non-increasing under inclusion (greedy construction); for
symmetric entrants with any count-dependent profit no monotonicity is
needed. The monotonicity is sharp: with a second factor an entrant can
raise another's profit, the entry stage can be matching pennies, and
then the only equilibrium is the mixed profile
\((\tfrac12,\tfrac12)\). For infinite pools with costs \(k_i\) and
impacts \(c_i\), an \(\varepsilon\)-equilibrium exists when
\(\inf k_i/c_i>0\), none exists when the infimum is \(0\), and exact
existence can fail even when it is positive. These statements are
recorded without proof, and no result of this chapter depends on them.

\section{Analytic boundary cases}\label{sec:law3-boundary}

The theorems above rest on observable entry. This section collects
what is proved when that premise is removed or weakened, and states
the boundary of what is proved.

\subsection{Hidden entry: collapse of the one-insider window}

\paragraph{Proposition (unanticipated second entrant).}
Against the pricing rule of the observable monopoly, the optimal
unanticipated second entrant earns
\[
 \frac{\pi_{\mathrm{dev}}(\Delta)}{\pi_1(\Delta)}=\frac{r\bigl(1-\sqrt{2(1-r)}\bigr)}{2r-1},\qquad r=r_1^*(q),
\]
and as \(D=\nu\Delta\downarrow0\),
\[
 \frac{\pi_{\mathrm{dev}}(\Delta)}{\pi_1(\Delta)}=1-2\sqrt D+2D+D^{3/2}+O(D^2).
\]
The set of normalized costs at which the pure one-insider profile
survives hidden entry is
\[
 W_{\mathrm{hid}}(\Delta)=\Bigl[\frac{\pi_{\mathrm{dev}}}{G_{\max}},\frac{\pi_1}{G_{\max}}\Bigr]
 =\Bigl[1-2\sqrt D+\tfrac12D+O(D^{3/2}),\ 1-\tfrac32D+O(D^2)\Bigr],
\]
of width \(2\sqrt{\nu\Delta}-2\nu\Delta+O(\Delta^{3/2})\to0\), while
the observable window has width tending to \(1\). The two lower
thresholds \(\pi_{\mathrm{dev}}\) and \(\pi_2\) cross exactly once, numerically at
\[
 \nu\Delta^*=0.3383704133761107\ldots .
\]
The hidden window is wider for
\(\nu\Delta>\nu\Delta^*\) and narrower for \(\nu\Delta<\nu\Delta^*\).

\begin{proof}
Use the deviation value derived in the next proposition with \(M=1\).
Then \(1-q r^{3/2}=2(1-r)\) and the profit ratio reduces to
\(r/(1+\sqrt{2(1-r)})\). Rationalization and the expansion
\(r=1-2D+10D^2+O(D^3)\) give the formulas. For uniqueness, \(r/(1+\sqrt{2(1-r)})\)
increases in \(q\), as does \(\pi_1/\pi_2\). Here is a rational
check of the latter assertion. On each interval
\([u,v]=[j/16,(j+1)/16]\), \(0\le j<16\), bound
\(\sqrt{r_1^*(u)}\) from below by \(a\) and
\(\sqrt{r_2^*(v)}\) from above by \(b\). Start with
\([7/10,1]\) and \([1/2,3/4]\), respectively, and bisect 24 times,
retaining the right half if the midpoint \(x\) satisfies
\((n+1)x^2-1<q x^3(1+(n-1)x^2)\), the left otherwise.
Using the lower and upper endpoints respectively gives in all 16 cases
\[
 \frac a{1-ua}-\frac b{1-vb}
 \left(1+\frac{2b^4(1+b^2)}{3+2b^2-9b^4}\right)>\frac3{100}.
\]
This bounds the log ratio derivative from below by the derivative
formula above, since \(Q_2\) decreases on the relevant range.
The deviation ratio to duopoly starts at \(3/(4\sqrt2)<1\)
as \(q\downarrow0\) and diverges as \(q\uparrow1\). Bisection gives
the stated crossing.
\end{proof}

\paragraph{Remark (no blanket statement about hidden entry).}
At \(\Delta=2^{-2},2^{-4},2^{-6},2^{-10},2^{-16},2^{-20}\) and unit
parameters, \(\pi_{\mathrm{dev}}/\pi_1=0.445,\,0.627,\,0.782,\,0.939,\,0.992,\,0.998\).
For fast trading the hidden one-insider window disappears and the
one-insider conclusion of Theorem E is lost; for
\(\nu\Delta>\nu\Delta^*\) hiding entry stabilizes the monopoly instead.
At small \(\Delta\) the conclusion of Theorem E therefore requires
observability for every normalized cost below
\(\pi_{\mathrm{dev}}/G_{\max}=1-2\sqrt{\nu\Delta}+O(\Delta)\); at large
\(\Delta\) it does not.

\paragraph{Proposition (hiding margins and the deviator's Riccati equation).}
In the observable-entry equilibrium with \(n\ge1\) insiders, let
\(r=r_n^*(q)\), let \(L_n\) be the immediate profit forgone by an
insider who withholds one period of trade and \(G_n\) the gain from the
information so retained, and \(M_n=L_n-G_n\). Then
\[
 b=\beta\lambda=(1-r)/n,\qquad A=\alpha\lambda=\frac{(n+1)r-1}{2nr}\in(0,1/2),
\]
\[
 1-\frac{G_n}{L_n}=\frac{(1-r)\bigl(1+(n-1)r\bigr)}{2n^2r^2},\qquad
 \frac{M_n\sqrt{\Sigma_{t-1}}}{s w^2}=\frac{(1-r)^{3/2}\bigl(1+(n-1)r\bigr)}{2n^3r^{3/2}} ,
\]
where \(w=v-p_{t-1}\ne0\) and \(s=\sigma\sqrt\Delta\). The
second-order condition \(1-A>\tfrac12\) holds for all
\(n\ge1\) and \(D>0\). For \(n=1\),
\[
 1-\frac{G_1}{L_1}=D-D^2+O(D^3),\qquad \frac{M_1\sqrt{\Sigma_{t-1}}}{s w^2}=\sqrt2\,D^{3/2}\bigl(1+O(D)\bigr),
\]
so both margins vanish with \(D\). For \(n\ge2\), \(r\to\bar r_n<1\)
and the relative margin stays of order one:
\(0.319386,\ 0.576193,\ 0.705518,\ 0.780327,\ 0.915084\) at
\(n=2,3,4,5,10\), tending to \(1\) as \(n\to\infty\).

An unanticipated additional insider who enters an observable
equilibrium of \(M\ge1\) incumbents faces the residual factor
\(r_M=r_M^*(q)\), and has continuation curvature \(A_d\)
and scaled order coefficient \(b_d\) given by
\[
 A_d(1-A_d)=q r_M^{3/2}/4,\quad A_d=(1-\sqrt{1-q r_M^{3/2}})/2,\quad
 b_d=\lambda_M\beta_{\rm dev}=\frac{r_M(1-2A_d)}{2(1-A_d)} .
\]
In particular at \(r_1=0.6,\ q\simeq0.43033148\), the incumbent has
\(b=0.4,\ A=1/6\), while \(A_d\simeq0.0527864,\ b_d\simeq0.283282\).
Conversely, a lone insider facing prices for \(M\) insiders has
\(A_d(1-A_d)=q/(4\sqrt{r_M})\), which has a real solution if and
only if \(q\le\sqrt{r_M}\), that is
\[
 D\ge D_{\mathrm{crit}}(M):=-\tfrac12\ln r_{\mathrm{crit}}(M),\qquad
 (M+1)r_{\mathrm{crit}}-1-r_{\mathrm{crit}}^2\bigl(1+(M-1)r_{\mathrm{crit}}\bigr)=0 ,
\]
with \(D_{\mathrm{crit}}(1)=0\), \(D_{\mathrm{crit}}(2)=0.440687\),
\(D_{\mathrm{crit}}(3)=0.635098\), \(D_{\mathrm{crit}}(4)=0.767977\)
and \(D_{\mathrm{crit}}(5)=0.870370\). Below \(D_{\mathrm{crit}}(M)\)
the best response of the lone insider against frozen beliefs is
unbounded.

\begin{proof}
Withholding changes the conditional mean gap from \(rw\) to
\((r+b)w\), leaving the noise variance unchanged. Thus
\[
 L_n=brw^2/\lambda,\quad
 G_n=A[(r+b)^2-r^2]w^2/\lambda,\quad
 M_n=(1-A)b^2 w^2/\lambda
\]
by \(b=(1-2A)r\). Substituting the impact identity gives the margins
and the monopoly expansion gives their limits.

Write \(r=r_M\), and let \(d=r\) with all incumbents present or
\(d=1\) when the deviator trades alone. Maximizing the quadratic in
Theorem U with incoming residual \(dw\) gives
\[
 b_d=\frac{d(1-2A_d)}{2(1-A_d)},\quad
 \lambda_t H_t=\frac{d^2}{4(1-A_d)},\quad
 A_d=q\lambda_t H_{t+1}=\frac{qd^2}{4\sqrt r(1-A_d)} .
\]
Finite-horizon iteration from zero increases to the smaller fixed
point when real. Without a real root it must reach or exceed one
in finitely many steps (a bounded increasing iteration below one
would have a fixed point or diverge at the pole), giving unbounded
gains. Substitution of \(q=\sqrt r\) gives the displayed threshold:
the sign of \(g_M(r)-\sqrt r\) is the sign of
\((1-r)((M-1)r^2+Mr-1)\).
For \(d=r\) the optimal residual multiplier is \(r/[2(1-A_d)]\).
Its square times \(q/\sqrt r\) is \(A_d/(1-A_d)<1\).
The gap second moment obeys this squared residual recursion with
additive noise variance \(\lambda_t^2s^2\). Hence its discounted
sum weighted by \(1/\lambda_t\) converges by geometric summation,
giving admissibility and a vanishing terminal value. Summing the
constant terms as in Theorem U gives
\[
 \pi_{\rm dev}=q\left[\frac{r^2\Sigma_0}{4(1-A_d)\lambda_1}
 +\frac{A_d\lambda_1s^2}{1-q\sqrt r}\right],\qquad
 \frac{\pi_{\rm dev}}{\pi_M}=
 \frac{Mr(1-q r^{3/2})}{4(1-A_d)(1-r)} .
\]
\end{proof}

\paragraph{Remark (who gains from hiding).}
For one incumbent the hidden entrant earns \(0.535575\,\pi_1\) at
\(D=1/8\), which is \(1.609181\,\pi_2\) there and \(5.088925\,\pi_2\)
at \(D=1/64\): the hidden second entrant does strictly better than an
observable duopolist. For two incumbents the hidden third entrant earns
\(0.349916\,\pi_2\) at \(D=1/8\), which is \(0.731993\,\pi_3\) there
and \(0.925809\,\pi_3\) at \(D=1/64\), below an observable triopolist.
As \(M\to\infty\) the ratio \(\pi_{\mathrm{dev}}/\pi_M\) tends to
\(\tfrac14\), the static Cournot best-response factor. In the
one-period benchmark an unobserved extra entrant earns exactly one
quarter of an incumbent's profit, so that at unit parameters the static
hidden monopoly window in cost is \([\tfrac18,\tfrac12]\) against
\([\tfrac{\sqrt2}6,\tfrac12]\) under observable entry.

\subsection{Hidden entry: bounds for every symmetric two-player equilibrium}

\paragraph{Proposition (uniform bounds, \(N=2\)).}
Consider any symmetric dynamic hidden-entry equilibrium with a pool of
two, exact Bayesian market making, entry decisions independent of the
value, and arbitrary (nonlinear, mixed, path-dependent) trading
strategies. Let \(p\) be the entry probability and
\(\bar V^{\mathrm{hid}}\) the lifetime-weighted price error. Then, for
every \(\Delta>0\) and with no convergence assumption:
\begin{enumerate}
\item \(p\le\min\bigl(1,\ G_\Delta/(2G_{\max}z)\bigr)\le\min\bigl(1,\tfrac1{2z}\bigr)\).
 In particular \(p\) is bounded away from \(1\) uniformly in \(\Delta\)
 whenever \(z>\tfrac12\).
\item
 \(\displaystyle\frac{\bar V^{\mathrm{hid}}}{\Sigma_0}\ \ge\ (1-p)^2\ \ge\ \Bigl(1-\frac{G_\Delta}{2G_{\max}z}\Bigr)_+^2\ \xrightarrow[\Delta\downarrow0]{}\ \Bigl(1-\frac1{2z}\Bigr)_+^2 .\)
\end{enumerate}

\begin{proof}
(1) Entry is individually rational, so the expected gross profit of
the informed is at least \(k\,\mathbb E[n]=2kp\); by Lemma M it is at
most \(G_\Delta\). (2) Write \(p_t=\mathbb E[v\mid\mathcal F_t]\).
Then \(\mathbb E[p_t^2]=\mathbb E[v\,p_t]=\mathbb E[v\,p_t\mathbf 1_{n\ge1}]\),
because on \(\{n=0\}\) the order flow is pure noise, independent of
\(v\), and entry is independent of \(v\). By the Cauchy--Schwarz
inequality
\(\mathbb E[p_t^2]\le\sqrt{\Sigma_0\,\mathbb P(n\ge1)}\,\sqrt{\mathbb E[p_t^2]}\),
so \(\mathbb E[p_t^2]\le\Sigma_0\,\mathbb P(n\ge1)\) and
\(\Sigma_t=\Sigma_0-\mathbb E[p_t^2]\ge\Sigma_0(1-p)^2\) for every
\(t\). Averaging over the lifetime and using (1) gives the claim.
\end{proof}

\paragraph{Proposition (integral lower bound on entry).}
In the setting of the previous proposition with \(p<1\), let
\(\pi':=p(2-p)/(1-p)\), \(m_a:=(\mathbb E|\mathcal N(0,1)|^a)^{1/a}\)
and
\[
 \tilde F_E(\pi'):=\sup_{\substack{\tilde b>0,\ \tau_{\max}>0,\ \rho>1\\ \rho(\rho-1)\tau_{\max}\tilde b^2<1}}
 \sqrt2\,\tilde b\int_0^{\tau_{\max}}e^{-\tau}\Bigl[1-m_\rho\,m_{\rho'}\,\pi'^{1/\rho'}\bigl(1-\rho(\rho-1)\tau\tilde b^2\bigr)^{-\frac{\rho+1}{2\rho}}\Bigr]d\tau ,
\]
with \(\rho'=\rho/(\rho-1)\). Along any sequence of such equilibria
with \(\Delta\downarrow0\), every limit point \(\bar p<1\) of the entry
probabilities satisfies \(\tilde F_E(\bar\pi')\le z\), where
\(\bar\pi'=\bar p(2-\bar p)/(1-\bar p)\). Since
\(\tilde F_E(\pi')\to+\infty\) as \(\pi'\downarrow0\), there is
\(p_{\min}(z)>0\) with \(p\ge p_{\min}(z,\Delta)\to p_{\min}(z)\) for
every \(z>0\); pure no-entry is never a hidden-entry equilibrium.
Moreover
\[
 \frac{\bar V^{\mathrm{hid}}}{\Sigma_0}\le1-\frac{1-q}{2\nu\Delta\,q}\,z^2(2p)^2\le1-2z^2p_{\min}(z,\Delta)^2 .
\]

\begin{proof}
Normalize \(V=v/\sqrt{\Sigma_0}\), \(P_j=p_j/\sqrt{\Sigma_0}\).
Under the law conditional on the focal player's absence,
\(\|P_j\|_{\rho'}\le m_{\rho'}(\pi')^{1/\rho'}\):
indeed \(P_j=E[V{\bf1}_{n>0}\mid\mathcal F_j]\) under the full law,
so apply Jensen and divide by the absence probability. Deviate by
ordering \(s\tilde b\sqrt D\,V\) each round through \(jD\le\tau_{\max}\),
where \(s=\sigma\sqrt\Delta\). Under absence, shifting the standardized
noise draws \(Z_i\) produces precisely the deviation flows, including
the rival's responses to history. The likelihood ratio is
\(L_j=\exp(\tilde b\sqrt D V\sum_{i\le j}Z_i-jD\tilde b^2 V^2/2)\).
Conditioning on \(V\) and integrating the Gaussian density gives
\[
 \|VL_j\|_\rho=m_\rho(1-\rho(\rho-1)jD\tilde b^2)^{-(\rho+1)/(2\rho)} .
\]
H\"older bounds the deviation's expected \(VP_j\) by the product of
these norms. As absence is optimal, the resulting lower bound on
normalized profit, the displayed integral with right Riemann sums of
mesh \(D\), cannot exceed \(z\). Pass to any converging subsequence
of entry probabilities for each fixed test, then take the supremum.
At \(p=0\) prices are zero even under finite noise shifts, allowing
arbitrarily large gains. For the limiting divergence first fix
\(\tau_{\max}=1\) and arbitrarily large \(\tilde b\), then take
\(\rho>1\) sufficiently close to one and let \(p\downarrow0\).
Define \(p_{\min}(z)\) as the infimum passing all limiting tests.
Compactness gives the asserted lower bound up to a vanishing slack.
Finally Lemma M and Cauchy--Schwarz give
\((2kp)^2\le s^2 q\sum q^j h_j/(1-q)\).
Summation by parts gives \(\bar V^{\rm hid}=\Sigma_0-\sum q^j h_j\),
and \(e^D-1\ge D\) completes the bound.
\end{proof}
The table gives numerical estimates from the limiting tests.

\begin{center}
\begin{tabular}{rrrrrr}
\hline
\(z\) & \(p_{\min}(z)\) & \(\min(1,\tfrac1{2z})\) & \((1-\tfrac1{2z})_+^2\) & \(1-2z^2p_{\min}^2\) & \(V_2(z)\)\\
\hline
0.05 & 0.25901 & 1.00000 & 0.00000 & 0.99967 & 0.03417\\
0.10 & 0.19304 & 1.00000 & 0.00000 & 0.99926 & 0.07000\\
0.25 & 0.07823 & 1.00000 & 0.00000 & 0.99924 & 0.18750\\
0.50 & 0.01282 & 1.00000 & 0.00000 & 0.99992 & 0.41667\\
0.60 & 0.00540 & 0.83333 & 0.02778 & 0.99998 & 0.52000\\
0.75 & 0.00126 & 0.66667 & 0.11111 & 1.00000 & 0.68750\\
0.90 & 0.00021 & 0.55556 & 0.19753 & 1.00000 & 0.87000\\
0.95 & 0.00010 & 0.52632 & 0.22438 & 1.00000 & 0.93417\\
\hline
\end{tabular}
\end{center}

\paragraph{Remark (static and revealed-count variants).}
In the one-period game with noise variance \(\sigma_l^2\), any
square-integrable profile with exact Bayesian pricing and symmetric
entry probability \(p\) satisfies
\(2p\,\Pi(p)=\mathbb E[n\,x(v-P)]=\mathbb E[uP]\le\sigma_l\sqrt{\Sigma_0}\,\sqrt{p(2-p)}\),
where \(u\) is the noise order. If entry is simultaneous and
unobserved at the entry decision but the count is announced before
trading, the game is the simultaneous game of Theorem T(E), and its
symmetric mixed equilibrium has the fast-trading limit
\(V_2(z)=(z^2+2z)/3\).

\paragraph{Theorem (hidden entry: rent--error frontier, entry bounds and floor).}
Let entry be hidden, with any pool, any \(\Delta>0\) and arbitrary
admissible trading strategies, and let \(U\) be one minus the
normalized lifetime-weighted price error. Write \(\Phi_{\mathrm f}\)
for the frontier function, denoted \(\Phi\) in the appendix. (i) The
total informed profit satisfies \(\Pi/G_{\max}\le\Phi_{\mathrm f}(U)\), where
\(\Phi_{\mathrm f}(U)=\inf_{c>-1}\sqrt{2I_0(c)(1+cU)}\),
\(I_0(c)=(c-\ln(1+c))/c^2\); \(\Phi_{\mathrm f}\le1\) with equality only at
\(U=\tfrac23\), that is at the error \(\tfrac13\), and the bound is
sharp as \(\Delta\downarrow0\) (Theorem~\ref{he:thm:frontier}).
(ii) No-entry is never an equilibrium, and for
\(\pi_2<k<\pi_{\mathrm{dev}}\) or \(k>\pi_1\) no equilibrium in the
linear class has a deterministic number of entrants
(Theorem~\ref{he:thm:nopure}). (iii) In every equilibrium
\(\mathbb E[n]\,z\le\min\{\Phi_{\mathrm f}(U),G_\Delta/G_{\max}\}<1\) for every
\(\Delta\), and in symmetric equilibria the entry probability is
bounded away from zero as \(\Delta\downarrow0\), also in the Poisson
pool (Theorem~\ref{he:thm:entry}). (iv) In every equilibrium the
normalized error is at least \(V_{\min}(z)>0\), a function of
\(z=k/G_{\max}\) alone, with \(V_{\min}(0.5)=0.0228\) and
\(V_{\min}(1)=0.1314\) (Theorem~\ref{he:thm:floor}). The same
hypotheses give the larger closed-form floor \(L_*(z)\), with
\(L_*(0.5)=0.0243\) and \(L_*(1)=0.2721\), and \(L_*(z)\ge\tfrac13\) for
\(z\ge1.0449\) (Theorem~\ref{hf:thm:floor}). (v) For two
potential insiders a symmetric equilibrium with endogenous entry
probability exists when orders and deviations are confined to a
compact class of capped Lipschitz strategies
(Theorem~\ref{dh2:thm:exist}). (vi) For one potential insider and a
single auction a trading equilibrium in unrestricted order functions
exists for every entry probability (Theorem~\ref{hu:thm:one}). (vii) In
every symmetric entry-rational profile with two potential insiders and
\(z>\tfrac12\) the normalized error is at least
\(\bigl((4z^2-1)/(4z^2+1)\bigr)^2\), which is larger than the limit
\((1-\tfrac1{2z})^2\) of the proposition on uniform bounds; the full
floor \(L_2(z)\) of Corollary~\ref{hu:cor:floor} exceeds \(\tfrac13\)
for \(z\ge0.743\) by numerical evaluation
(Section~\ref{hu:sec:bandnum}). The proofs are in
Appendix~\ref{app:hidden_entry}. Existence in unrestricted strategies
for two or more potential insiders or for more than one auction,
the limit of the error and the comparison with observable mixed entry
remain open (Section~\ref{he:sec:status}).

\subsection{The Poisson pool under hidden entry}

Let \(N\to\infty\) with \(Np_N\to\mu\), so that the count is Poisson.
Normalize \(w:=v/\sqrt{\Sigma_0}\sim\mathcal N(0,1)\) and time
\(\tau=\nu t\); let \(\hat p_\tau\) be the normalized price,
\(E_P(\tau):=\mathbb E[\hat p_\tau^2]\in[0,1]\), which is nondecreasing,
and
\[
 U:=1-V^{\mathrm{hid},\infty}(z)=\int_0^\infty e^{-\tau}E_P(\tau)\,d\tau .
\]
By the Slivnyak--Mecke formula the law of the other entrants as seen by
a potential entrant is the unconditional law. For a deterministic odd
measurable deviation \(\tilde u(\tau,w)\) put
\[
 B(\tau,w):=\int_0^\tau\tilde u(s,w)^2\,ds,\qquad
 \mu_1(\tau):=\mathbb E_w[w\,\tilde u(\tau,w)],\qquad
 I_1:=\int_0^\infty e^{-\tau}\mu_1(\tau)\,d\tau .
\]
The results of this subsection are necessary conditions. They apply to
any continuous-time profile in which informed order rates are adapted
and square integrable, the price is the conditional mean of \(w\) given
the flow, the deviation flow law is absolutely continuous with respect
to the equilibrium flow law with the Girsanov density used below, and
no potential entrant gains more than \(k\) by entering. Existence of
such an equilibrium is not proved, and neither is its identification
with the limit of finite-pool equilibria as \(\Delta\downarrow0\).

\paragraph{Theorem (weighted outer bound).}
Let \(\lambda(\tau)\ge0\) and \(\omega(\tau)>0\) be nonincreasing
deterministic functions with
\(\int_0^\infty e^{-\tau}\omega(\tau)\,d\tau=1\), put
\(\Lambda_1:=\int_0^\infty e^{-\tau}\lambda(\tau)\,d\tau\) and
\[
 \mathcal V(\tau;\lambda):=\mathbb E_w\bigl[\tilde u(\tau,w)^2e^{B(\tau,w)}\bigr]-2\lambda(\tau)\mu_1(\tau)+\lambda(\tau)^2 .
\]
In every Poisson-pool hidden-entry equilibrium with normalized cost
\(z\),
\[
 z\ \ge\ \sqrt2\,I_1-\sqrt2\,\Lambda_1\,U-\sqrt{2U}\,\sqrt{\int_0^\infty e^{-\tau}\,\frac{\mathcal V(\tau;\lambda)}{\omega(\tau)}\,d\tau}\ .
\]

\begin{proof}
A potential entrant who uses \(\tilde u\) must not gain more than
\(k\). Its expected trade against the value contributes
\(\sqrt2\,I_1\) in units of \(G_{\max}\). The loss from the price is
controlled by a change of measure from the equilibrium law \(P\) to
the law \(Q\) with the deviator present: with \(L_\tau\) the Girsanov
density, \(\mathbb E_P[L_\tau^2\mid w,X_{-j}]=e^{B(\tau,w)}\), and
\[
 \mathbb E_Q[\tilde u\,\hat p_\tau]=\lambda(\tau)E_P(\tau)+\mathbb E_P\bigl[(\tilde uL_\tau-\lambda(\tau)w)\hat p_\tau\bigr]
 \le\lambda(\tau)E_P(\tau)+\sqrt{E_P(\tau)\,\mathcal V(\tau;\lambda)} .
\]
Since \(E_P\) is nondecreasing and \(\lambda,\omega\) are
nonincreasing, Chebyshev's sum inequality under the probability measure
\(e^{-\tau}d\tau\) gives
\(\int e^{-\tau}\lambda E_P\le\Lambda_1U\) and
\(\int e^{-\tau}\omega E_P\le U\). The Cauchy--Schwarz inequality
applied to
\(\sqrt{\omega E_P}\cdot\sqrt{\mathcal V/\omega}\) completes the proof.
\end{proof}

\paragraph{Theorem (tail-split outer bound).}
Conditionally on \((w,X_{-j})\) the density has the exact log-normal
law \(L_\tau=\exp(sZ-\tfrac12s^2)\) with \(s=s(\tau,w):=\sqrt{B(\tau,w)}\)
and \(Z\sim\mathcal N(0,1)\). For any cutoff \(z_0(\tau)\in\mathbb R\)
put
\[
 \mathcal V_{\mathrm{in}}(\tau;\lambda,z_0):=\mathbb E_w\bigl[\tilde u^2e^{s^2}\Phi(z_0-2s)-2\tilde u\,\lambda\,w\,\Phi(z_0-s)\bigr]+\lambda^2 ,
\]
and, with \(\Phi_t=\Phi(s-z_0)\), \(\phi_t=\phi(s-z_0)\),
\[
\begin{gathered}
 m_+(\tau):=\tfrac12\mathbb E_w\bigl[|\tilde u|\Phi_t\bigr],\qquad
 T_{\mathrm{DV}}(\tau;z_0):=2m_+(\tau)\sqrt{2D^+_{\mathrm{KL}}(\tau)},\\
 D^+_{\mathrm{KL}}(\tau):=\frac{\tfrac12\mathbb E_w\bigl[|\tilde u|\bigl(\Phi_t(\ln|\tilde u|+\tfrac12s^2)+s\phi_t\bigr)\bigr]}{m_+(\tau)}-\ln m_+(\tau) .
\end{gathered}
\]
Then, with \(I_{\mathrm{tail}}:=\int_0^\infty e^{-\tau}T_{\mathrm{DV}}(\tau;z_0)\,d\tau\),
\[
 z\ \ge\ \sqrt2\,(I_1-I_{\mathrm{tail}})-\sqrt2\,\Lambda_1\,U-\sqrt{2U}\,\sqrt{\int_0^\infty e^{-\tau}\,\frac{\mathcal V_{\mathrm{in}}(\tau;\lambda,z_0)}{\omega(\tau)}\,d\tau}\ .
\]

\begin{proof}
Split \(L_\tau=L_\tau\mathbf 1_{Z\le z_0}+L_\tau\mathbf 1_{Z>z_0}\).
On the main region the Cauchy--Schwarz step of the previous proof
applies with \(\mathcal V_{\mathrm{in}}\), whose Gaussian integrals are
explicit. On the tail, odd symmetry reduces the term to
\(2\,\mathbb E_P[A_+\hat p_\tau]\) with
\(A_+:=\mathbf 1_{w>0}|\tilde u|L_\tau\mathbf 1_{Z>z_0}\ge0\) of mean
\(m_+\). By Jensen's inequality \(\hat p_\tau\) is dominated by
\(w\) in the convex order, so
\(\mathbb E_P[e^{\theta\hat p_\tau}]\le e^{\theta^2/2}\) for all
\(\theta\), and the Donsker--Varadhan variational formula gives
\(\mathbb E_P[A_+\hat p_\tau]\le m_+\sqrt{2D^+_{\mathrm{KL}}}\). The
time integration is as before.
\end{proof}

\paragraph{Corollary (separation near the top; interval-certified).}
Let \(V_\infty(z)=z(1-\tfrac13\ln z)\) be the observable-entry Poisson
limit of \eqref{eq:law3-VN}. For every Poisson-pool hidden-entry
equilibrium,
\[
 V^{\mathrm{hid},\infty}(z)<V_\infty(z)\qquad\text{for all }z\in[0.97227,\,1].
\]

\begin{proof}
Solving the tail-split bound for \(U\) with an explicit
piecewise-constant odd deviation (nine time bins on \([0,12]\), five
bins in \(|w|\)) gives a lower bound on \(U\), hence an upper bound
\(V_{\mathrm{UB}}(z)\) on \(V^{\mathrm{hid},\infty}(z)\). The
inequality \(V_{\mathrm{UB}}(z)<V_\infty(z)\) is verified in
outward-rounded interval arithmetic at 50 digits on \(1387\)
contiguous cells covering \([0.97227,1]\), with a proved enclosure of
the complementary error function (alternating series with Leibniz
remainder below a switch point, enveloping asymptotic series above it)
and a proved remainder for the small-mass branch of the tail term. The
weighted bound alone, whose integrals are elementary for
piecewise-constant deviations, certifies the same inequality on
\([0.97573,1]\).
\end{proof}

\paragraph{Remark (why separation holds near \(z=1\), and where it stops).}
As \(z\uparrow1\),
\(1-V_\infty(z)=\tfrac23(1-z)+O((1-z)^2)\to0\), while a hidden-entry
equilibrium keeps \(U>0\) at \(z=1\): against a market maker who
learned nothing a single hidden entrant would earn more than the cost.
The certified values are \(V_{\mathrm{UB}}=0.98227248,\,0.98299263,\,0.98368560\)
against \(V_\infty=0.98659955,\,0.99331661,\,1\) at
\(z=0.98,\,0.99,\,1\). The certified interval is the top \(2.77\) per
cent of \((0,1]\). For interior costs the method cannot separate: at
\(z=0.5\) the certified bound is \(0.88517218\) against
\(V_\infty(0.5)=0.61552453\), and even the idealized variant in which
the log-normal factor \(e^B-1\) is replaced by the Gaussian
relative-entropy factor \(B\) gives \(0.78578\) at \(z=0.5\) and
exceeds \(V_\infty\) at \(z=0.10,\,0.25,\,0.50,\,0.75\). The slack of
the time-weighting step is small (\(0.327195\) against the exact
maximum \(0.325338\) over nondecreasing \(E_P\) at \(z=0.5\)), so the
obstruction lies in bounding the response to a single non-adaptive
deviation by the aggregate constraint on \(E_P\) alone. Whether
\(V^{\mathrm{hid},\infty}(z)<V_\infty(z)\) on \((0,0.97227)\) is open.

\subsection{One-shot Bayesian entry with proportional trading cost}

Let \(v\sim\mathcal N(0,1)\) and \(Z\sim\mathcal N(0,1)\) be
independent, let two entrants submit orders \(x_1,x_2\) with
\(X=x_1+x_2\), let the market maker observe \(Y=X+Z\) and set
\(P=\mathbb E[v\mid Y]\), and let trading cost \(\kappa|x|\) with
\(\kappa=\sqrt{2k}\). The per-player net profit of a symmetric profile
is
\[
 J=\tfrac12\bigl(\mathbb E[PZ]-\kappa\,\mathbb E|X|\bigr),
\]
since \(\mathbb E[(v-P)X]=\mathbb E[PZ]=:G\).

\paragraph{Proposition (variance bound).}
Let \(Z\) be independent of \((v,x_1,x_2)\), with
\((v-P)x_i\in L^1\). Put
\(r_v:=\mathbb E[\operatorname{Var}(v\mid Y)]\) and
\(D_Z:=\mathbb E[\operatorname{Var}(Z\mid Y)]\), the minimum
mean-square error of \(X\) from \(Y\). Then
\[
 G\le\sqrt{D_Z(1-D_Z)} .
\]

\begin{proof}
First, \(G=\mathbb E[P\,\mathbb E[Z\mid Y]]\le\sqrt{(1-r_v)(1-D_Z)}\)
by the Cauchy--Schwarz inequality, because
\(\mathbb E[P^2]=1-r_v\) and
\(\mathbb E[\mathbb E[Z\mid Y]^2]=1-D_Z\). Second,
\(\operatorname{Cov}(v,Z)=0\) and the law of total covariance give
\(G=-\mathbb E[\operatorname{Cov}(v,Z\mid Y)]\le\sqrt{r_vD_Z}\). The
first bound is decreasing and the second increasing in \(r_v\), and
they coincide at \(r_v=1-D_Z\).
\end{proof}

\paragraph{Proposition (certified bracket).}
At \(k=0.05\), so that \(\kappa=\sqrt{0.1}\), the supremum of \(J\)
over all profiles satisfies
\[
 0.15478670330680\ \le\ \sup J\ \le\ 0.19308511\ <\ 0.20 .
\]
The lower bound is attained by an explicit odd piecewise-linear order
rule with seven segments, whose value is enclosed in
\([0.15478670330680,\,0.15480742111463]\) by interval arithmetic at 50
digits. The upper bound is the Legendre dual built on the variance
bound; its core inequality is formalized in the Lean module
\texttt{G24LegendreCore}. An entry fee of \(0.20\) therefore exceeds
the net profit of every profile. Both bounds are computer-assisted, and
neither the order rule nor the dual certificate is reproduced here.

\paragraph{Remark (barrier of the dual).}
No dual that uses only \(G\le\sqrt{D_Z(1-D_Z)}\) can fall below
\(0.19010769\): the symmetric three-point order distribution on
\(\{-2.1670,0,2.1670\}\) with outer masses \(0.06293\) has
\(D_Z=0.319963\), \(\mathbb E|X|=0.272736\) and relaxed value
\(0.19010769\), although its actual value under the monotone coupling
with \(v\) is \(0.10192848\). Closing the bracket requires a bound on
\(-\mathbb E[\operatorname{Cov}(v,Z\mid Y)]\) that uses the Gaussian law
of \(v\); this is open, as are the uniqueness and oddness of the
maximizer.

\paragraph{Proposition (the maximizer is not an equilibrium).}
Let \((x^*,x^*)\) be a symmetric pure profile with differentiable price
\(P(y)=\mathbb E[v\mid2x^*(v)+Z=y]\) and
\(\mathbb E[P'(Y)\mid v]>0\) on \(\{x^*(v)>0\}\). A player who best
responds to \(x^*\) with a positive order satisfies
\[
 v-\mathbb E[P(Y)\mid v]-x_i\,\mathbb E[P'(Y)\mid v]=\kappa ,
\]
while a maximizer of the joint profit
\(\mathbb E[(v-P(2x+Z))\,2x]-2\kappa\,\mathbb E|x|\) at the same price
function satisfies the same equation with \(2x\) in place of \(x_i\).
Hence at any smooth interior symmetric profile that maximizes joint
profit against its own price function held fixed, each active type
strictly gains by trading more, by the wedge
\(x^*(v)\,\mathbb E[P'(Y)\mid v]>0\). The maximizer of \(J\) itself
also moves the Bayesian price function, so its first-order condition
carries a further term; for it the profitable deviation is established
only numerically, below.

\begin{proof}
Differentiate
\(\mathbb E[(v-P(x_i+x^*(v)+Z))x_i\mid v]-\kappa x_i\) in \(x_i\), and
\(\mathbb E[(v-P(2x+Z))2x\mid v]-2\kappa x\) in \(x\).
\end{proof}

\noindent At the piecewise-linear rule of the lower bound the expected
individual gain from deviation is \(0.036434\) per player and the mean
wedge is \(0.110340\) (numerical values).

\subsection{Boundary of the proved theory}

\paragraph{Remark (open problems).}
\begin{enumerate}
\item For the dynamic hidden-entry game with unobserved count and
 Bayesian mixture pricing, Appendix~\ref{app:hidden_entry} proves
 existence of a symmetric equilibrium with endogenous entry
 probability only in a compact class of capped Lipschitz strategies
 with capped deviations (Theorem~\ref{dh2:thm:exist}) and, without a
 cap, for one potential insider and a single auction at each entry
 probability (Theorem~\ref{hu:thm:one}), and proves
 bounds that hold for every equilibrium (Theorems~\ref{he:thm:entry}
 and~\ref{he:thm:floor}, Corollary~\ref{hu:cor:floor}). Existence in
 unrestricted strategies for two or more potential insiders or for more
 than one auction, an equilibrium at a prescribed cost for one potential
 insider, uniqueness, the existence and the value of the \(\Delta\downarrow0\)
 limit of the price error, both iterated limits and all joint-scaling
 paths remain open; Section~\ref{he:sec:status} gives the exact status.
\item Numerical evidence, which proves nothing, indicates a boundary
 between fine and coarse clocks. At \(D=1/8\) and exogenous entry
 probability \(0.8\) with at most two entrants, a lone entrant gains
 from withholding trade in the first period (ex-ante gain at least
 \(0.00658\pm0.00026\)), which is consistent with
 \(1-G_1/L_1=\Theta(D)\); duopolists lose from every tested deviation.
 At \(D=1/4\) with entry probability at most \(0.8\), and at
 \(D\ge1/2\), twelve tested deviations gain at most \(3\times10^{-4}\);
 this bounds exploitability from below over the tested class only.
 Numerically computed two-player stationary profiles in linear
 strategies at \(z=0.5\) have errors between \(0.23\) and \(0.30\) on
 the grids examined, below \(V_2(0.5)=0.416667\), but at these entry
 probabilities the profiles admit large profitable deviations when
 \(\Delta\) is small (Section~\ref{he:sec:num}) and are not evidence
 about equilibrium values; the comparison in the limit is open.
\item Uniqueness in Theorem U beyond the affine Markov class (the symmetric
 gap-Markov profiles with history-independent pricing error of
 Proposition~\ref{nu:thm:levy-cramer} are linear; for \(n=1\),
 Theorem~\ref{dn:thm:unique} proves uniqueness among smooth Markov pricing
 rules that support a classical value function in continuous time, and
 Section~\ref{dn:sec:dt} treats three discrete-time classes; pricing rules
 that depend on the path of the order flow, and \(n\ge2\), are open);
 non-exponential lifetimes; a closed form for \(\hat\Delta(k)\); exact
 entry existence for infinite pools whose cost-to-impact ratios
 accumulate; the sharp growth of unrestricted nonlinear static profits
 as the entry probability tends to zero.
\item The bridge from the price-taking floor of Law II to the capacity
 bound of the auction model is not formal.
\end{enumerate}

\paragraph{Remark (computer-assisted statements of this chapter).}
The statements of this chapter that rest on machine computation are
labelled where they are stated. They are the sharp ratio bound of
Section~\ref{sec:law3-descent} (interval arithmetic on sixteen
intervals), the monotonicity of \(\pi_1/\pi_2\) used for the uniqueness
of the crossing \(\nu\Delta^*\) in Section~\ref{sec:law3-boundary}
(rational bisection on sixteen intervals), the separation corollary for
the Poisson pool (interval arithmetic on \(1{,}387\) cells) and the
certified bracket for one-shot entry with proportional cost. Two further
computations enter later sections: the enclosure of the ratios
\(R_{i,j}\), \(i\le40\), reported in Section~\ref{sec:dr6}, on which the
proof of Theorem DR6 does not depend, and the two orderings of constants
of Remark~\ref{cs:rem:constants} used in Section~\ref{sec:dr5}. The
programs for the sharp ratio bound, the \(1{,}387\)-cell Poisson-pool
separation and the \(i\le40\) enclosure of Section~\ref{sec:dr6} are
distributed in \texttt{verification/\allowbreak generators}
(Table~\ref{tab:vt:shipped}) and have been rerun from the distributed
copies with all printed decimals matching the recorded outputs (in the
Poisson-pool check a floating-point optimizer proposes the witness and
outward-rounded interval arithmetic certifies the inequalities for that
witness); the proportional-cost one-shot bracket belongs to the
distributed generator in
\texttt{verification/\allowbreak generators/\allowbreak sec4\_4\_scope\_constants}
and is reported from its recorded run. No program is distributed for the
sixteen-interval rational bisection of \(\pi_1/\pi_2\) in
Section~\ref{sec:law3-boundary} (whose brackets, \(24\) bisections and
threshold \(3/100\) are specified in the text) or for the two orderings
of constants of Remark~\ref{cs:rem:constants}.

\section{Disclosure reversal: setting, loss and entry count}\label{sec:dr-setting}

The entry count of the preceding sections is a step function of the
variance at stake. Public information lowers that variance. A better
public report can therefore cross a threshold of the step function,
remove an insider, and raise the error of the price. The remaining
sections quantify this effect.

\paragraph{Definition (report, loss).}
One fact \(v\sim\mathcal N(0,S)\) is announced at
\(L\sim\mathrm{Exp}(\nu)\). Before trading everyone observes a
Gaussian report of \(v\); let \(s\in(0,S]\) be the variance that
remains after the report. Reports are Blackwell-ordered by garbling,
and a smaller \(s\) is a better report. After the report the lot of
Assumption A is traded with prior variance \(\Sigma_0=s\), a pool of
\(N\) potential buyers of the fact at cost \(k\), and observable entry
counts. The \emph{loss} is the expected squared error of the last
public price before the announcement, counted from time zero,
\[
 D:=\nu\,\mathbb E\int_0^L(v-p_t)^2\,dt .
\]
By Theorem U the profit of each of \(n\) buyers is
\(\pi_n=b_n\sqrt s\), where \(b_n=b_n(\Delta):=\sigma\sqrt\Delta\,\Theta(r_n^*(q),q)/n\)
does not depend on \(s\). Write \(r_n=r_n^*(q)\),
\(\bar r:=\bar r_2\) and \(B:=C_2\sigma/2=0.9183\,\sigma\).

\paragraph{Lemma DR0 (the loss).}
In the equilibrium with \(n\) buyers the loss is \(D=s\,f_n\) with
\[
 f_n=\frac{1-q}{1-q\,r_n},\qquad f_0=1 ,
\]
and \(f_n\) is strictly decreasing in \(n\ge0\). Moreover:
\begin{enumerate}
\item[(a)] \(f_n\ge1-q\) for all \(n\ge1\), and \(f_2<(1-q)/(1-\bar r)\).
\item[(b)] \(f_1>\tfrac13\) for every \(\Delta>0\), and
 \(f_1\to\tfrac13\) as \(\Delta\to0\).
\item[(c)] \(f_2/(\nu\Delta)\to1/(1-\bar r)\) as \(\Delta\to0\). For
 \(0<\Delta\le\Delta_e\) and \(q_e=e^{-\nu\Delta_e}\),
 \(f_2(\Delta)\ge(1-q)/(1-q_e\,r_2^*(q_e))\).
\item[(d)] \(b_2/\sqrt\Delta\to B\) and \(b_1\to\sigma/\sqrt{2\nu}\) as
 \(\Delta\to0\).
\end{enumerate}

\begin{proof}
The price error equals \(\Sigma_t=s\,r_n^t\) on
\([t\Delta,(t+1)\Delta)\) and the announcement time has density
\(\nu e^{-\nu u}\), so
\[
 D=\nu\sum_{t\ge0}s\,r_n^t\int_{t\Delta}^{(t+1)\Delta}e^{-\nu u}\,du=s(1-q)\sum_{t\ge0}(q\,r_n)^t=\frac{s(1-q)}{1-q\,r_n}.
\]
With no buyer no information is traded and \(f_0=1\). Monotonicity in
\(n\) is that of \(r_n\).

(a) \(1-q\,r_n\le1\); and \(r_2<\bar r\), \(q<1\) give
\(1-q\,r_2>1-\bar r\).

(b) Write \(r=r_1\) and \(\varepsilon=1-q\). The root equation gives
\(q=(2r-1)/r^{3/2}\) and \(f_1=\varepsilon/(\varepsilon+q(1-r))\), so
\(f_1\ge\tfrac13\) if and only if \(2\varepsilon\ge q(1-r)\). With
\(\varepsilon=(r^{3/2}-2r+1)/r^{3/2}\) and
\(q(1-r)=(2r-1)(1-r)/r^{3/2}\) the inequality becomes
\[
 h_0(r):=2r^{3/2}+2r^2-7r+3\ge0 .
\]
Now \(h_0(1)=0\), \(h_0'(r)=3r^{1/2}+4r-7\) with \(h_0'(1)=0\), and
\(h_0''(r)=\tfrac32r^{-1/2}+4>0\). A convex function with a double
zero at \(1\) is positive on \(r<1\), and \(r_1<1\). The limit follows
from \(1-q=\nu\Delta+O(\Delta^2)\) and
\(1-r_1=2\nu\Delta+O(\Delta^2)\).

(c) As \(q\uparrow1\), \(r_2^*(q)\uparrow\bar r\), so
\(1-q\,r_2\to1-\bar r\), and \((1-q)/(\nu\Delta)\to1\). For the lower
bound, \(q\ge q_e\) gives \(r_2^*(q)\ge r_2^*(q_e)\), hence
\(1-q\,r_2^*(q)\le1-q_e\,r_2^*(q_e)\).

(d) \(\Theta\) is continuous at \((\bar r,1)\) with
\(\Theta(\bar r,1)=C_2\), so \(b_2/\sqrt\Delta\to C_2\sigma/2\); and
\(\pi_1\to G_{\max}=\sigma\sqrt{s/(2\nu)}\).
\end{proof}

\paragraph{Definition (pools and pure entry).}
Three situations are distinguished throughout: (i) a \emph{finite
pool} \(N<\infty\); (ii) a \emph{limit of finite games} as
\(N\to\infty\); (iii) an \emph{infinite game}, \(N=\infty\) with
simultaneous independent actions. A \emph{pure equilibrium with \(n\)
entrants} is a profile in which exactly \(n<\infty\) buyers enter and
no buyer wants to switch. Put
\[
 s_i:=\Bigl(\frac k{b_i}\Bigr)^2,\qquad \bar n(s):=\#\{i\ge1:\ s>s_i\}=\#\{i\ge1:\ \pi_i>k\}.
\]
By rent descent \(s_1<s_2<\cdots\), and \(\bar n(s)<\infty\) for every
\(k>0\) because \(\pi_n\to0\).

\paragraph{Lemma DR0\('\) (entry count).}
Let all buyers have the same cost \(k\), and let \(k\ne\pi_n\) for all
\(n\).
\begin{enumerate}
\item[(a)] \emph{Simultaneous pure entry, finite pool or infinite
 game.} Every pure equilibrium has the entry count
 \(n(s)=\min(\bar n(s),N)=\#\{i\le N:\ s>s_i\}\).
\item[(b)] \emph{Sequential, irrevocable, publicly registered entry,
 finite pool.} The unique subgame-perfect equilibrium has the same
 count \(n(s)=\min(\bar n(s),N)\).
\item[(c)] \emph{Limits of finite games.} Along any sequence of finite
 pools with \(N\ge\bar n(s)\) the count is \(\bar n(s)\). No statement
 is made about a sequential game with infinitely many movers, in which
 backward induction has no starting point.
\end{enumerate}

\begin{proof}
Entering as the \(n\)th buyer pays \(\pi_n-k\). A profile with \(n\)
entrants is a Nash equilibrium if and only if \(\pi_n>k\) and either
\(\pi_{n+1}<k\) or \(n=N<\infty\). By rent descent
\(\{n:\pi_n>k\}=\{1,\dots,\bar n\}\) is an initial segment, so
\(n=\min(\bar n,N)\) is the only solution; and
\(\pi_n=b_n\sqrt s>k\) if and only if \(s>s_n\). For sequential entry
with a finite pool, backward induction from the last mover yields
entry if and only if \(\pi_{n+1}>k\) given \(n\) earlier entrants, and
the same chain of inequalities gives the count.
\end{proof}

\paragraph{Remark (the count is a statement about the institution).}
Lemma DR0\('\) treats pure and sequential entry. Independent
randomization gives other equilibria in the window
\(\pi_2<k<\pi_1\) (Theorems DR3 and DR4). A statement about ``the''
entry count is a statement about the entry institution and about
equilibrium selection.

\section{Theorem DR1: the sharp jump}\label{sec:dr1}

Write \(D(s):=s\,f_{n(s)}\) for the loss as a function of the variance
left by the report, at fixed \(\Delta\) and \(k\), and
\[
 \mathcal R(S):=\sup_{0<s_b<s_a\le S}\bigl[D(s_b)-D(s_a)\bigr]\ \ge0
\]
for the largest increase of the loss caused by a Blackwell improvement
of the report within \((0,S]\).

\paragraph{Theorem DR1 (the sharp jump).}
Let the entry count be that of Lemma DR0\('\).
\begin{enumerate}
\item[(a)] \(D\) is increasing in \(s\) on each interval on which
 \(n(s)\) is constant, and at each threshold \(s_i\) it jumps down, as
 \(s\) rises, by \(s_i(f_{i-1}-f_i)\). In particular an improvement of
 the report across \(s_2\) raises the loss by \(s_2(f_1-f_2)\).
\item[(b)] \(\mathcal R(S)\ge s_2(f_1-f_2)\) if \(N\ge2\) and
 \(s_2<S\).
\item[(c)] \(\mathcal R(S)\le\max\{s_1,\ s_2f_1\mathbf 1[s_2\le S],\ S f_2\}\).
\item[(d)] Let \(k\to0\) and \(\Delta\to0\) jointly in any manner, at
 fixed \(S\). Then \(\limsup\mathcal R(S)/S\le\tfrac13\). If
 \(N\ge2\) and \(\Delta=k^2/(B^2\kappa S)\) with \(\kappa\in(0,1)\) fixed, then
 \(\mathcal R(S)/S\to\kappa/3\); for \(\kappa>1\),
 \(\mathcal R(S)/S\to0\). Consequently
 \(\sup_\kappa\lim\mathcal R(S)/S=\tfrac13\), approached as
 \(\kappa\uparrow1\).
\end{enumerate}

\begin{proof}
(a) On an interval of constant count \(D(s)=s\,f_n\) is linear with
positive slope. At \(s_i\) the count goes from \(i-1\) to \(i\) as
\(s\) rises, so \(D\) drops from \(s_if_{i-1}\) to \(s_if_i\).

(b) Take \(s_a=s_2(1+\eta)\) and \(s_b=s_2(1-\eta)\) with \(\eta>0\)
so small that \(s_a\le S\), \(s_a<s_3\) and \(s_b>s_1\). Then
\(n(s_a)=2\), \(n(s_b)=1\) and
\(D(s_b)-D(s_a)=s_2[(1-\eta)f_1-(1+\eta)f_2]\to s_2(f_1-f_2)\).

(c) Let \(s_b<s_a\le S\) with counts \(n_b\le n_a\). If
\(n_b=n_a=n\), then \(D(s_b)-D(s_a)=(s_b-s_a)f_n<0\). If \(n_b=0\),
then \(D(s_b)=s_b<s_1\). If \(n_b=1<n_a\), then
\(s_b<s_2\le s_a\le S\) and \(D(s_b)<s_2f_1\). If \(n_b\ge2\), then
\(D(s_b)\le s_bf_2\le S f_2\). In every case
\(D(s_b)-D(s_a)\le D(s_b)\).

(d) By Lemma DR0(d), \(s_1/S=(k/b_1)^2/S\to0\); also \(f_2\to0\) and
\(f_1\to\tfrac13\), so (c) gives the first claim. With
\(\Delta=k^2/(B^2\kappa S)\) and \(b_2^2=B^2\Delta(1+o(1))\),
\(s_2/S\to\kappa\). For \(\kappa<1\), (b) gives
\(\mathcal R/S\ge(s_2/S)(f_1-f_2)\to\kappa/3\) and (c) gives the same
upper limit. For \(\kappa>1\), \(s_2>S\) eventually, the middle term
of (c) is absent and \(\mathcal R/S\le\max\{s_1/S,f_2\}\to0\).
\end{proof}

\paragraph{Corollary DR1\('\) (two reports).}
For small \(\eta>0\) the two Gaussian reports with posterior variances
\(s_2(1-\eta)\) and \(s_2(1+\eta)\) are Blackwell-ordered: the better
one garbles to the worse one by adding independent Gaussian noise.
Their difference in precision tends to zero with \(\eta\), and the
difference of their terminal losses tends to
\(s_2(f_1-f_2)\), which converges to \(\kappa S/3\) along
\(\Delta=k^2/(B^2\kappa S)\).

\paragraph{Remark (normalization, and the scope of the figure \(\tfrac13\)).}
The loss measured against the remaining variance \(s\) would give
\(f_1-f_2\to\tfrac13\) trivially and would exaggerate a small
denominator at small \(s\). The normalization by the prior variance
\(S\) makes the bound a fraction of what is at stake before the
report. The figure \(\tfrac13\) is a statement about \(k\to0\): then
\(s_1/S\to0\) and the step from one buyer to none carries no mass.
Without that restriction the supremum is \(\tfrac23\) (Theorem DR6),
reached at the exit step; the bound (c) is consistent with it, since
its first term is at most \(S\), but is not sharp. Theorem DR1 is a
statement under observed entry. Under hidden entry the one-insider
window narrows for \(\nu\Delta<0.33837\). In the fast-trading limit
its lower boundary sits at \(s=(k/b_{\mathrm{dev}})^2=O(k^2)\), with
\(b_{\mathrm{dev}}:=\pi_{\mathrm{dev}}/\sqrt s\to\sigma/\sqrt{2\nu}\),
and since the loss never exceeds \(s\), any jump there is \(O(k^2)\).

\section{Theorem DR6: the unrestricted supremum is two thirds}\label{sec:dr6}

Consider observed pure entry with a pool
\(N\in\{1,2,\dots,\infty\}\), common cost \(k\), loss
\(D(s)=s\,f_{n(s)}\) and \(n(s)=\#\{i\le N:\ s>s_i\}\). For
\(1\le i\le N\) and \(0\le j<i\) put
\[
 R_{i,j}(q):=\Bigl(\frac{b_i(q)}{b_{j+1}(q)}\Bigr)^2f_j(q)-f_i(q) .
\]

\paragraph{Theorem DR6 (exact unrestricted supremum).}
\begin{enumerate}
\item[(a)] Over all \((\sigma,\nu,\Delta,k,S,N)\) with
 \(\sigma,\nu,\Delta,k,S>0\) and \(N\ge1\) finite or infinite,
 \[
  \sup\frac{\mathcal R(S)}S=\frac23 ,
 \]
 and the supremum is not attained at any finite \(\Delta>0\).
\item[(b)] For every fixed \(N\ge1\) and every fixed \((\sigma,\nu,S)\)
 the value \(\tfrac23\) is approached as \(\Delta\downarrow0\) and
 \(\delta\downarrow0\) with the cost
 \(k=b_1(\Delta)\sqrt{S(1-\delta)}\), which tends to
 \(\sigma\sqrt{S/(2\nu)}\), and the two reports straddling the exit
 threshold \(s_1\): \(s=S\) and \(s'=s_1(1-\varepsilon)\),
 \(\varepsilon\downarrow0\).
\item[(c)] Theorem DR1(d) sends \(k\to0\) at fixed \(S\); then
 \(s_1/S\to0\), the exit step \((i,j)=(1,0)\) carries no mass, and
 the second-buyer step \((i,j)=(2,1)\) is left with upper limit
 \(\tfrac13\). Dropping the restriction \(k\to0\) doubles the
 supremum.
\end{enumerate}

\begin{proof}
\emph{Step 1 (reduction).} Let \(s'<s\le S\) with
\(j=n(s')\le i=n(s)\). If \(j=i\), then \(D(s')-D(s)=(s'-s)f_i<0\). If
\(j<i\), then \(s'\le s_{j+1}\), so \(D(s')\le s_{j+1}f_j\) (for
\(j=0\) this reads \(D(s')=s'\le s_1\)); and \(s>s_i\) gives
\(D(s)=s\,f_i>s_if_i\), with \(s_i<S\). Hence
\[
 D(s')-D(s)<s_{j+1}f_j-s_if_i=s_i\,R_{i,j},
\]
because \(s_{j+1}/s_i=(b_i/b_{j+1})^2\); the factor
\(\sigma\sqrt\Delta\) cancels in the ratio, so \(R_{i,j}\) depends on
\(q\) alone. Conversely, letting \(s'\uparrow s_{j+1}\) and
\(s\downarrow s_i\), which is possible whenever \(s_i<S\), the bound is
approached. Therefore
\[
 \frac{\mathcal R(S)}S=\max\Bigl\{0,\ \sup_{i\le N,\ s_i<S,\ j<i}\frac{s_i}S\,R_{i,j}(q)\Bigr\}\le\max\Bigl\{0,\sup_{i,j,q}R_{i,j}(q)\Bigr\}.
\]
The choice \(k=b_i(\Delta)\sqrt{S(1-\delta)}\) gives
\(s_i=S(1-\delta)<S\), so \(s_i/S\) can be brought arbitrarily close
to \(1\) from below. With \(k=b_i\sqrt S\) exactly, \(s_i=S\) and
\(n(S)=i-1\), so the ratio \(1\) is reached only in the limit
\(\delta\downarrow0\). Hence the supremum over parameters equals
\(\sup\{R_{i,j}(q):i\ge1,\ 0\le j<i,\ q\in(0,1)\}\). For \(N=1\) only
\((i,j)=(1,0)\) exists.

\emph{Step 2 (rational parametrization of the monopoly).} Put
\(t=\sqrt{r_1(q)}\in(1/\sqrt2,1)\). The root equation for \(n=1\)
reads \((2r-1)/r^{3/2}=q\), so
\[
 q(t)=\frac{2t^2-1}{t^3},\qquad q'(t)=\frac{3-2t^2}{t^4}>0\ \text{ on }(1/\sqrt2,1),
\]
and \(t\mapsto q\) is a strictly increasing bijection onto \((0,1)\).
By the identities \((1-t)(1+t-t^2)=1-2t^2+t^3\) and
\((1-t)(1+2t)=1+t-2t^2\),
\[
 1-q=\frac{(1-t)(1+t-t^2)}{t^3},\qquad 1-q\,t^2=\frac{(1-t)(1+2t)}t,\qquad
 f_1(t)=\frac{1-q}{1-q\,t^2}=\frac{1+t-t^2}{t^2(1+2t)} .
\]
On \((1/\sqrt2,1)\) the numerator \(1+t-t^2\) is positive with
derivative \(1-2t<0\), and the denominator is positive and increasing.
Hence \(f_1\) is strictly decreasing in \(t\), from
\(f_1(1/\sqrt2)=1\) at \(q\downarrow0\) to \(f_1(1)=\tfrac13\) at
\(q\uparrow1\). This gives a second proof of Lemma DR0(b).

\emph{Step 3 (upper bound \(R_{i,j}<\tfrac23\)).} There are three
exhaustive cases.

Case 1, \(i=1\), \(j=0\):
\(R_{1,0}=1-f_1<1-\tfrac13=\tfrac23\).

Case 2, \(i\ge2\), \(j=0\): by the rent-descent theorem
\(\mathrm{Agg}_i<\mathrm{Agg}_1\), so
\(b_i/b_1=\tfrac1i\,\mathrm{Agg}_i/\mathrm{Agg}_1<\tfrac1i\le\tfrac12\)
and \(R_{i,0}=(b_i/b_1)^2-f_i<\tfrac14<\tfrac23\).

Case 3, \(j\ge1\), \(i>j\): by rent descent \(b_i/b_{j+1}\le1\), and
\(f_j\le f_1\); also \(f_i=(1-q)/(1-q\,r_i)>1-q\). So
\(R_{i,j}\le f_j-f_i<f_1(q)-(1-q)\). Split at the rational point
\(t_0=13/16\). If \(t\le t_0\), then \(f_1<1\) and the monotonicity of
\(q(t)\) give
\[
 f_1-(1-q)<q(t)\le q(t_0)=\frac{1312}{2197}<\frac23,\qquad\text{since }3\cdot1312=3936<4394 .
\]
If \(t>t_0\), then \(1-q>0\) and the monotonicity of \(f_1\) give
\[
 f_1-(1-q)<f_1(t_0)=\frac{2360}{3549}<\frac23,\qquad\text{since }3\cdot2360=7080<7098 .
\]
Thus \(R_{i,j}<\tfrac23\) for all \((i,j,q)\). Since \(s_i/S<1\), this
gives \(\mathcal R(S)/S<\tfrac23\) for every finite \(\Delta\), which
is non-attainment.

\emph{Step 4 (sharpness).} Fix \(N\ge1\) and \((\sigma,\nu,S)\). For
\(\Delta>0\) and \(\delta,\varepsilon\in(0,1)\) put
\(k=b_1(\Delta)\sqrt{S(1-\delta)}\), so that \(s_1=S(1-\delta)<S\).
For \(N=1\), \(n(S)=1\). For \(N\ge2\) and \(\Delta\) small,
\(b_2(\Delta)<b_1(\Delta)\sqrt{1-\delta}\), because
\(b_2=O(\sqrt\Delta)\) and \(b_1\to\sigma/\sqrt{2\nu}\); hence
\(s_2>S\) and again \(n(S)=1\). With \(s'=s_1(1-\varepsilon)\),
\(n(s')=0\) and \(D(s')=s'\), so
\[
 \frac{\mathcal R(S)}S\ge\frac{D(s')-D(S)}S=(1-\delta)(1-\varepsilon)-f_1(q) .
\]
Letting \(\delta,\varepsilon,\Delta\downarrow0\), so that
\(f_1\downarrow\tfrac13\), gives \(\liminf\mathcal R/S\ge\tfrac23\),
and \(k\to\sigma\sqrt{S/(2\nu)}\) along the sequence.
\end{proof}

\paragraph{Remark (the supremum is one minus the monopoly limit).}
The value \(\tfrac23\) is \(1-\tfrac13\), and the \(\tfrac13\) is not
new. It is the limit \(f_1\to\tfrac13\): the lifetime-weighted residual
variance of a single insider who trades continuously until an
exponentially distributed announcement, for whom
\(\Sigma_t=\Sigma_0e^{-2\nu t}\) and
\(\nu\int_0^\infty e^{-\nu t}e^{-2\nu t}\,dt=\tfrac13\). \citet{kyle1985} and \citet{back1992} provide the
fixed-horizon monopoly benchmarks. \citet[Theorem~3]{caldenteystacchetti2010} give a linear Markovian equilibrium for a random deadline; the case used here is their zero-volatility case, a fixed Gaussian value known from birth, with a constant announcement hazard.
The exit step compares no insider, with loss equal
to the whole remaining variance, against one insider, with loss one
third of it, so the reversal at the exit threshold is the complement
of a known number. What Theorem DR6 adds is that no other step, for
any number of buyers and any clock, exceeds the exit step, that the
bound is approached for every pool size and every
\((\sigma,\nu,S)\), and that it is never attained at a finite clock.

\paragraph{Remark (verification status of DR6).}
The proof above is a complete argument given Theorem U and the
rent-descent theorem. Steps 2 and 3 and the algebra of Step 4 are
formalized in the Lean module \texttt{DR6RationalCore}
(namespace \texttt{Fama.DR6}, standard axioms only), with rent descent
and the ordering of the \(f_n\) as hypotheses. An interval-arithmetic
computation encloses every \(R_{i,j}\) with
\(i\le40\) on \(q\in[0,1]\) from the root equation and verifies the
approaching family at three parameter points. The reduction of Step 1
and the equilibrium structure of the entry game are not formalized. The
Lean library also proves \(f_1(q)\to\tfrac13\) as \(q\uparrow1\) and
\(f_2(q)\to0\) (theorem \texttt{Fama.DisclosureReversal.f1\_tendsto}). Floating-point evaluation of the
approaching sequences at
\((\sigma,\nu,S,N)=(2.1,0.4,3.7,1)\), \((0.6,3.2,1.1,2)\) and
\((1.7,1.3,0.85,10)\) gives \(0.666666666418\), \(0.666666666076\) and
\(0.666666666308\). Two sharper facts are supported by numerical
evaluation only and are not used in the proof: \(R_{i,0}<0\) for every
\(i\ge2\), with \(R_{2,0}/(\nu\Delta)\to-0.44275\) as \(q\uparrow1\);
and \(\sup_{j\ge1,\,i>j}R_{i,j}=\tfrac13\), approached as
\(q\uparrow1\) at \((i,j)=(2,1)\) with
\[
 \tfrac13-R_{2,1}(q)=\Bigl(\frac1{1-\bar r}-\frac{11}9\Bigr)(1-q)+O\bigl((1-q)^2\bigr)\approx0.907091\,(1-q) .
\]
The surrogate \(f_1(q)-(1-q)\) of Case 3 exceeds \(\tfrac13\) near
\(q\approx0.95\), where its peak is \(0.3391\), so it cannot establish
the bound \(\tfrac13\) for all \(q\); the analytic statement with
\(\tfrac13\) is Theorem DR1(d), which concerns \(k\to0\).

\paragraph{Remark (one-period benchmark).}
In the one-period Gaussian Kyle market with noise variance
\(\sigma_l^2\), \(f_n=1/(n+1)\) and the entry thresholds are
\(V_n=k^2n(n+1)^2/\sigma_l^2\), so
\[
 R^{\mathrm{FV}}_{i,j}=\frac{(j+2)^2}{i(i+1)^2}-\frac1{i+1} .
\]
For \((i,j)=(1,0)\) this is \(\tfrac12\), approached as
\(V_1\uparrow S\). For
\(j=0\), \(i\ge2\):
\(R^{\mathrm{FV}}_{i,0}=[4-i(i+1)]/[i(i+1)^2]\le-2/[i(i+1)^2]<0\), with
supremum \(0\) over \(i\). For \(j\ge1\), \(i>j\):
\(R^{\mathrm{FV}}_{i,j}\) is increasing in \(j\), the maximum over
\(j<i\) is at \(j=i-1\), where
\(R^{\mathrm{FV}}_{i,i-1}=1/[i(i+1)]\le\tfrac16\), attained at
\((2,1)\); and for \(i\ge j+2\),
\(R^{\mathrm{FV}}_{i,j}=[(j+2)^2-i(i+1)]/[i(i+1)^2]\le0\), because
\(i(i+1)\ge(j+2)(j+3)>(j+2)^2\). The one-period suprema are therefore
\(\tfrac12\) without restriction and \(\tfrac16\) excluding exit, and
the dynamic auction raises them to \(\tfrac23\) and \(\tfrac13\),
factors of \(\tfrac43\) and \(2\). The one-period numbers are derived
here from equations (12) and (13) of \citet{fosterviswanathan1993};
they are not statements of that paper. The inequality for \(j\ge1\) is
formalized in Lean as \texttt{Fama.FosterViswanathan.R\_FV\_case3\_le}
(module \texttt{FV1993}).

\section{Theorem DR2: dispersed second cost}\label{sec:dr2}

\paragraph{Assumption (two buyers with a dispersed cost).}
Buyer A has cost \(k_A=k_A(\Delta)<\pi_2(\Delta,s)\) for all \(s\) in
the range considered. Buyer B has cost \(k_B=\sqrt\Delta\,H\), where \(H\) is
observed by both buyers and the market maker before entry, is
independent across facts and of \(v\), and has a continuous
distribution function \(F\) with density \(h\). Any further potential
buyer has cost above \(\pi_2(\Delta,s)\) on the range, and so cannot
profitably enter alongside A. The loss is averaged over facts.

\paragraph{Lemma DR2.0.}
For fixed \(H\ne B_\Delta\sqrt s\) the unique pure equilibrium is: A
alone if \(H>B_\Delta\sqrt s\), both if \(H<B_\Delta\sqrt s\), where
\(B_\Delta:=b_2/\sqrt\Delta\to B\). The expected loss is
\[
 \bar D_\Delta(s)=s\bigl[f_1+(f_2-f_1)F(B_\Delta\sqrt s)\bigr] .
\]

\begin{proof}
A further buyer who entered would be alone, since alongside any rival
he earns at most \(\pi_2\), below his cost; but then A would join and
earn \(\pi_2-k_A>0\). So no further buyer enters, A faces at most B,
and A enters in every equilibrium, since entry pays at least
\(\pi_2-k_A>0\). B enters facing A if and only if
\(b_2\sqrt s>\sqrt\Delta H\). Averaging \(s\,f_n\) over \(H\) gives
the formula; the tie has probability zero.
\end{proof}

\paragraph{Theorem DR2 (dispersion does not remove the reversal).}
Let \(0<s_{\min}<S\).
\begin{enumerate}
\item[(a)]
 \(\sup_{s\in[s_{\min},S]}\bigl|\bar D_\Delta(s)-\tfrac13s[1-F(B\sqrt s)]\bigr|\to0\)
 as \(\Delta\to0\).
\item[(b)] If \(h\) is continuous on an open interval \(J\) of values
 \(x=B\sqrt s\), then
 \(\bar D_\Delta'(s)\to\tfrac13\bigl[1-F(x)-\tfrac12x\,h(x)\bigr]\)
 uniformly on compact subsets of \(J\). Hence on every compact
 \(K\subset J\) on which \(x\,h(x)\ne2[1-F(x)]\), for \(\Delta\)
 small, \(\bar D_\Delta\) is decreasing in \(s\), so that a better
 report raises the expected loss, at exactly those \(s\) with
 \[
  x\,h(x)>2\,[1-F(x)] .
 \]
\item[(c)] If \(H\sim U[a,b]\), the adverse set is
 \(x\in(\max(a,\tfrac23b),b)\); for \(U[0.8,1]\) it is \((0.8,1)\) and
 carries the whole mass of \(H\). Improving the report from \(x=b\) to
 \(x=a\) raises the aggregate loss, in the limit, by
 \(\tfrac{a^2}{3b^2}S_b\) with \(S_b:=b^2/B^2\), which is
 \(0.2133\,S_b\) for \(a=0.8\), \(b=1\). If
 \(F(x)=1-e^{-x^\varsigma}\) (Weibull), the adverse set is
 \(x^\varsigma>2/\varsigma\); for \(\varsigma=4\) it is
 \(x>2^{-1/4}=0.8409\), of mass \(e^{-1/2}=0.6065\).
\item[(d)] A point mass \(H\equiv H_0\) gives the jump of Theorem DR1.
\end{enumerate}

\begin{proof}
(a) \(f_1\to\tfrac13\), \(f_2\to0\) and \(B_\Delta\to B\) by Lemma DR0.
A continuous distribution function is uniformly continuous, so
\(F(B_\Delta\sqrt s)\to F(B\sqrt s)\) uniformly on \([s_{\min},S]\).

(b) Differentiating Lemma DR2.0 with \(x=B_\Delta\sqrt s\) and
\(dx/ds=x/(2s)\),
\[
 \bar D_\Delta'(s)=\bigl[f_1-(f_1-f_2)F(x)\bigr]-(f_1-f_2)\,\tfrac12\,x\,h(x),
\]
which converges as stated, uniformly on compact subsets of \(J\).

(c) For \(U[a,b]\), \(F=(x-a)/(b-a)\) and \(h=1/(b-a)\) on \((a,b)\),
so the condition reads \(x>2(b-x)\). For the aggregate change take
\(s_a=S_b\), where \(F=1\) and \(\bar D\to0\), and \(s_b=a^2/B^2\),
where \(F=0\) and \(\bar D\to s_b/3\). For the Weibull law
\(h=\varsigma x^{\varsigma-1}e^{-x^\varsigma}\) and the condition
reads \(\varsigma x^\varsigma>2\).

(d) With a unit step at \(H_0\), \(\bar D_\Delta(s)=s\,f_2\) for
\(B_\Delta\sqrt s>H_0\) and \(s\,f_1\) below, and the jump at
\((H_0/B_\Delta)^2\) is \(s_2(f_1-f_2)\).
\end{proof}

\paragraph{Remark (conditions of DR2).}
The statement is conditional on a second cost proportional to
\(\sqrt\Delta\); that scaling is the reason the dispersion survives
the limit. For \(U[a,b]\) the density is discontinuous at the
endpoints of the adverse set, and (b) is applied away from them. The
adverse region has positive mass without any atom of \(F\), under pure
observed entry; it does require pure entry (Theorems DR3 and DR4).
The case of a rival who observes \(H\) privately and registers
publicly, with endogenous commitment of the first mover, is open.

\section{Theorems DR3 and DR4: independent entry removes the jump}\label{sec:dr34}

In this section \(N\ge2\) symmetric buyers have a common cost \(k\) in
the window \(\pi_2<k<\pi_1\). Entry decisions are independent private
randomizations \(\rho_j\in[0,1]\), counts become public before
trading, and the loss is \(D=s\,\mathbb E f_n\) with \(n\) the random
number of entrants.

\paragraph{Theorem DR3 (two buyers).}
\begin{enumerate}
\item[(a)] There are exactly three Nash equilibria: the asymmetric
 pure profiles \((1,0)\) and \((0,1)\), and the symmetric mixed
 profile \((p,p)\) with
 \[
  p=\frac{\pi_1-k}{\pi_1-\pi_2}\in(0,1).
 \]
\item[(b)] In the mixed equilibrium
 \(D/s=\psi(p):=(1-p)^2+2p(1-p)f_1+p^2f_2\), and
 \(\psi\le(1-p)(1-p+2f_1)+f_2\) with
 \(1-p=(k-\pi_2)/(\pi_1-\pi_2)\le k/(\pi_1-\pi_2)\).
\item[(c)] As \(k\to0\) and \(\Delta\to0\) with \(\Delta=O(k^2)\)
 small enough that \(\pi_2<k\), the mixed equilibrium has
 \(D/s\to0\), whereas the pure one-entrant profile has
 \(D/s=f_1\to\tfrac13\).
\item[(d)] \(p(s)\) is increasing in \(s\) with
 \(p'(s)=k/[2s(\pi_1-\pi_2)]\), \(p\to0\) at \(s_1^+\) and \(p\to1\)
 at \(s_2^-\); the mixed branch of \(D\) is continuous at both ends.
 With \(w:=k/(\pi_1-\pi_2)\),
 \(D'(s)=\psi(p)+\tfrac12w\,\psi'(p)\) and
 \[
  D'(s_2^-)=\frac{f_2\pi_1-f_1\pi_2}{\pi_1-\pi_2}<0\quad\text{for all small }\Delta .
 \]
 A better report still raises the loss locally, but the size of the
 increase vanishes by (e).
\item[(e)] With \(\Delta=\bar\Delta(k)=(2k/(C_2\sigma))^2/S\), the
 window covers all \(s\in(s_1,S]\) and
 \(\sup_{s\le S}D_{\mathrm{mix}}(s)/S\to0\) as \(k\to0\).
\end{enumerate}

\begin{proof}
(a) The count of equilibria is the case \(N=2\) of Theorem T(E),
item 2; the direct argument gives \(p\) in closed form. If the other
buyer enters with probability \(\rho\), entering
yields \(u(\rho)=\rho\pi_2+(1-\rho)\pi_1-k\), strictly decreasing from
\(u(0)>0\) to \(u(1)<0\) with \(u(p)=0\). The best response is \(1\) if
\(\rho<p\), \(0\) if \(\rho>p\), and arbitrary if \(\rho=p\). If
\(\rho_2<p\), then \(\rho_1=1>p\), whose best response is
\(\rho_2=0\); symmetrically for \(\rho_1<p\). If \(\rho_2=p\), buyer 2
is indifferent only if \(\rho_1=p\).

(b) \(n\sim\mathrm{Bin}(2,p)\) gives \(\psi\), and \(p^2\le1\),
\(2p(1-p)\le2(1-p)\) give the bound.

(c) \(1-p\le k/(\pi_1-\pi_2)\to0\) because
\(\pi_1-\pi_2\to G_{\max}>0\), and \(f_2\to0\).

(d) With \(\pi_i=b_i\sqrt s\), \(\pi_i'=\pi_i/(2s)\), the numerator of
\(p'\) is
\(\pi_1'(\pi_1-\pi_2)-(\pi_1-k)(\pi_1'-\pi_2')=k(\pi_1-\pi_2)/(2s)\),
the terms in \(\pi_1\pi_2\) cancelling. Then
\(D'=\psi+s\,\psi'(p)p'\) with
\(\psi'(p)=-2(1-p)+2(1-2p)f_1+2pf_2\). At \(s_2^-\): \(p=1\),
\(k=\pi_2\), \(\psi=f_2\), \(\psi'=-2f_1+2f_2\), so
\(D'(s_2^-)=f_2+w(f_2-f_1)\) with \(w=\pi_2/(\pi_1-\pi_2)\). As
\(\Delta\to0\),
\(f_2\pi_1/(f_1\pi_2)\sim[\nu\Delta\,G_{\max}/(1-\bar r)]/[B\sqrt{s\Delta}/3]=O(\sqrt\Delta)\),
so the sign is negative. Continuity: \(p\to0\) at \(s_1\) gives
\(D=s_1\), the no-entry value, and \(p\to1\) at \(s_2\) gives
\(D=s_2f_2\).

(e) For \(s\le S\), \(\pi_2\le B\sqrt{s\bar\Delta}\le k\), so every
\(s\in(s_1,S)\) is in the window. Given \(\eta\in(0,1)\): for
\(s\le\eta S\), \(D\le s\le\eta S\); for \(s\in[\eta S,S]\),
\(1-p\le k/(b_1\sqrt{\eta S}-B\sqrt{S\bar\Delta})\to0\) and
\(D/S\le(1-p)(1-p+2f_1)+f_2\to0\). Hence
\(\limsup_k\sup_sD/S\le\eta\) for every \(\eta\).
\end{proof}

\paragraph{Theorem DR4 (any number of mixers; finite pools and their limits).}
Let \(\pi_2<k<\pi_1\) and let entry be by independent randomization
in a finite pool \(N\ge2\).
\begin{enumerate}
\item[(a)] \emph{Classification.} In any equilibrium either (i)
 exactly one buyer enters with probability \(1\) and the others stay
 out, or (ii) there is a set of \(m\in\{2,\dots,N\}\) mixers with
 \(\rho_j\in(0,1)\), no certain entrant, all other buyers inactive,
 and all mixers use the same \(p_m\), the unique root of
 \(\mathbb E\,\pi_{1+\mathrm{Bin}(m-1,p)}=k\). Conversely, for each
 \(m\in\{2,\dots,N\}\) and each choice of \(m\) mixers this is an
 equilibrium.
\item[(b)] \emph{Sandwich.} With \(x_m=(1-p_m)^{m-1}\),
 \(\dfrac{k-\pi_2}{\pi_1-\pi_2}\le x_m\le\dfrac k{\pi_1}\).
\item[(c)] \emph{Uniform bound.} If \(\kappa:=k/\pi_1\le e^{-1}\),
 then
 \[
  \frac Ds=\mathbb E f_n\le\kappa+2\kappa\ln(1/\kappa)\,f_1+f_2
 \]
 for every \(m\in\{2,\dots,N\}\) and every finite \(N\ge2\).
\item[(d)] Hence \(D/s\to0\) as \(k\to0\), \(\Delta\to0\) inside the
 window, uniformly in \(m\in\{2,\dots,N\}\), along any sequence of
 finite pools \(N\to\infty\), and in the Poisson limit of finite
 equilibria with \(m\,p_m\to\lambda\).
\end{enumerate}

\begin{proof}
(a) This is item 2 of Theorem T(E), with remaining variance \(s\) in
place of \(\Sigma_0\): in the window a certain entrant excludes every
other buyer, since their entry pays at most \(\pi_2<k\), and without
a certain entrant the mixers number \(m\ge2\) and share the unique
root \(p_m\).

(b) This is the sandwich of the fixed-\(z\) limit theorem of
Section~\ref{sec:mixed-limits}, whose proof uses only
\(0<\pi_{1+j}\le\pi_2\) for \(j\ge1\).

(c) With \(n\sim\mathrm{Bin}(m,p)\), \(p=p_m\):
\(\mathbb E f_n\le\mathbb P(n=0)+\mathbb P(n=1)f_1+f_2\). Now
\(\mathbb P(n=0)=(1-p)^m\le x\le\kappa\) and
\(\mathbb P(n=1)=m\,p\,x\). Put
\(y=\ln(1/x)=(m-1)\ln\tfrac1{1-p}\ge(m-1)p\), so
\((m-1)p\,x\le y\,e^{-y}\). The function \(y\,e^{-y}\) is decreasing
for \(y\ge1\), and \(y\ge\ln(1/\kappa)\ge1\), so
\((m-1)p\,x\le\kappa\ln(1/\kappa)\). Also \(p\,x\le\kappa\). Hence
\(\mathbb P(n=1)\le\kappa(1+\ln(1/\kappa))\le2\kappa\ln(1/\kappa)\).

(d) \(\kappa\to0\) because \(\pi_1\to G_{\max}\); \(f_2\to0\);
\(f_1\le1\). The bound (c) depends on neither \(m\) nor \(N\).
\end{proof}

\paragraph{Remark (scope of DR4 for an infinite pool).}
Theorem DR4 is a statement about finite pools and about limits of
finite games. In an infinite game, countably many buyers who all use
the same positive mixing probability generate infinitely many entrants
almost surely, by the Borel--Cantelli lemma. For an infinite pool one
must therefore either pass to the limit of finite games, to which the
uniform bound (c) and its consequence (d) apply, or specify payoffs
for an infinite count and prove that the active set is finite. Neither
theorem covers correlated equilibria or public recommendations, nor
costs with \(k\ge\pi_1\) or \(k\le\pi_2\), for which the count is
given by Lemma DR0\('\) and Theorem T(E).

\paragraph{Corollary (the entry protocol decides).}
With the same technology, the same fact, the same clock and public
entry counts: under coordinated pure entry or observed sequential
purchase the limiting loss is \(\tfrac13\) of the remaining variance
and the reversal of Theorem DR1 occurs; under the symmetric mixed
equilibrium of independent entry the limiting loss is \(0\) and the
reversal vanishes; the asymmetric pure-monopoly equilibria of the same
window (DR3(a), DR4(a)(i)) keep the loss at \(\tfrac13\). The result
depends on the entry institution (a priority queue, a registry, a sale
of exclusive rights, a cost shock correlated across buyers) and on
equilibrium selection. That coordinated and independent entry differ
is a standard fact about entry games, and \citet[footnote~15]{fosterviswanathan1993} note that a simultaneous model with entry
probabilities responds continuously to its parameters; the content
here is the size of the difference in the stated joint limit.

\section{Theorem DR5: the trading interval as an instrument}\label{sec:dr5}

\paragraph{Definition (welfare).}
A producer chooses an action \(a\) before the announcement to minimize
\(\lambda(a-v)^2\), \(\lambda>0\), using the last public price, so the
expected loss is \(\lambda\,s\,f_n\). Trading transfers cancel;
acquisition costs are real. Welfare, to be minimized, with \(n\)
buyers at clock \(\Delta\) is
\[
 W(\Delta;s,k):=\lambda\,s\,f_n(\Delta)+n\,k .
\]
Waiting costs and trading frictions other than the loss are not in
\(W\).

\paragraph{Assumption (entry and the treatment of equality).}
There are two potential buyers with sequential public purchase; the
case of a larger pool is item (e) below. Without a subsidy a buyer who
is indifferent stays out, so the count is \(n=2\) if \(\pi_2>k\),
\(n=1\) if \(\pi_2\le k<\pi_1\), and \(n=0\) if \(\pi_1\le k\). When a
planner pays a transfer \(\tau\) per buyer, the exact transfer
\(\tau=k-\pi_2\) leaves the second buyer indifferent. To implement
\(n=2\), one of two conventions is adopted and stated: either
(T1) a subsidized buyer enters at equality, \(\pi_n+\tau\ge k\); or
(T2) the transfer carries a strictly positive premium,
\(\tau=k-\pi_2+\varepsilon_k\) with \(0<\varepsilon_k=o(k^2)\), which
makes entry strictly optimal, and the welfare cost is the infimum over
such premiums.

\paragraph{Theorem DR5 (delay induces duplication).}
Let \(s\) be fixed, \(k\) small, and
\[
 \chi:=\frac{\lambda\,\nu}{B^2(1-\bar r)} .
\]
\begin{enumerate}
\item[(a)] \emph{Fast trading.}
 \(\lim_{\Delta\to0}W=\lambda s/3+k\), so
 \(W-2k\to\lambda s/3-k>0\) for \(k<\lambda s/3\). A planner who can
 mandate \(n\) and takes \(\Delta\to0\) attains
 \(\min\{\lambda s,\ \lambda s/3+k,\ 2k\}\), which equals \(2k\) if
 and only if \(k\le\lambda s/3\).
\item[(b)] \emph{Delay.}
 \(\inf_{\Delta>0}W(\Delta;s,k)=2k+\chi\,k^2\,(1+o(1))\) as
 \(k\to0\), independently of \(s\) at this order. The infimum is
 approached from above as
 \(\Delta\downarrow\Delta^*:=\inf\{\Delta:\pi_2>k\}\), where
 \(\Delta^*=k^2/(B^2s)\,(1+o(1))\).
\item[(c)] \emph{One clock for all reports.} For
 \(s\in[s_{\min},S]\) with \(s_{\min}>0\) and one common \(\Delta\),
 \[
  \inf_\Delta\max_s\bigl[W(\Delta;s,k)-2k\bigr]=\chi\,k^2\,\frac S{s_{\min}}\,(1+o(1)),
 \]
 approached by \(\Delta\) just above \(k^2/(B^2s_{\min})\).
\item[(d)] \emph{Targeted subsidy.} Let the planner pay each of the
 two sequential buyers the transfer \(\tau\) of convention (T1) or
 (T2) when \(\pi_2\le k\), with a mark-up \(\mu\ge0\) for the marginal
 cost of public funds. Both buyers must be paid. With \(\Delta\)
 chosen optimally, the infimum of the excess over \(2k\) is, to
 leading order,
 \[
  2\mu k-\frac{\mu^2}\chi\quad\text{if }\mu<\chi k,\qquad\chi k^2\quad\text{if }\mu\ge\chi k .
 \]
 Under (T1) the infimum is taken over \(\Delta\); under (T2) it is
 taken over \(\Delta\) and over the premiums
 \(0<\varepsilon_k=o(k^2)\), and it is not attained. For a common
 clock, delay beats the pure subsidy (\(\Delta\to0\), cost
 \(2\mu k\)) if and only if \(\mu>\chi k\,S/(2s_{\min})\).
\item[(e)] \emph{Larger pool.} With \(N\ge3\) potential buyers,
 (a) and (b) hold unchanged.
\end{enumerate}

\begin{proof}
(a) For \(\Delta\to0\), \(\pi_2\le B\sqrt{s\Delta}\to0<k\) and
\(\pi_1\to G_{\max}>k\) for \(k<G_{\max}\), so \(n=1\) and
\(f_1\to\tfrac13\). The planner's candidates are \(\lambda s\) for
\(n=0\), \(\lambda s f_1+k\to\lambda s/3+k\) for \(n=1\), and
\(2k+\lambda s f_2\to2k\) for \(n=2\).

(b) \emph{Lower bound.} Fix \(\Delta_e=k\), so that \(\Delta_e\to0\)
and \(\Delta_e/k^2\to\infty\). (i) If \(n\le1\), then
\(W\ge\lambda sf_1+k>\lambda s/3+k\) for \(n=1\) by Lemma DR0(b), and
\(W=\lambda s\ge\lambda s/3+k\) for \(n=0\) when
\(k\le2\lambda s/3\); in both cases \(W-2k\ge\lambda s/3-k\gg k^2\).
(ii) If \(n=2\) and \(\Delta>\Delta_e\), then
\(W-2k=\lambda sf_2\ge\lambda s(1-q)\ge\lambda s(1-q_e)\gg k^2\) by
Lemma DR0(a). (iii) If \(n=2\) and \(\Delta\le\Delta_e\), then
\(\Delta\in A:=\{\Delta\le\Delta_e:\pi_2>k\}\) and
\(\Delta\ge\Delta^*=\inf A\). By Lemma DR0(c), with
\(q^*:=e^{-\nu\Delta^*}\ge q\),
\[
 W-2k=\lambda sf_2\ge\frac{\lambda s(1-q)}{1-q_e\,r_2^*(q_e)}\ge\frac{\lambda s(1-q^*)}{1-q_e\,r_2^*(q_e)} ,
\]
and as \(k\to0\), \(1-q_e\,r_2^*(q_e)\to1-\bar r\) and
\(1-q^*\sim\nu\Delta^*\). By Lemma DR0(d),
\(\pi_2(\Delta)=(B+o(1))\sqrt{s\Delta}\) uniformly on
\(\Delta\le\Delta_e\), so \(\pi_2<k\) for
\(\Delta<(1-\epsilon)k^2/(B^2s)\) and \(\pi_2>k\) at
\(\Delta=(1+\epsilon)k^2/(B^2s)\), for every \(\epsilon>0\) and small
\(k\); hence \(\Delta^*=(1+o(1))k^2/(B^2s)\) and in region (iii)
\(W-2k\ge\chi k^2(1-o(1))\). \emph{Upper bound.} Take \(\Delta\in A\)
with \(\Delta\downarrow\Delta^*\). Then \(n=2\) and
\(f_2<(1-q)/(1-\bar r)\), so
\(W-2k\le\lambda s(1-q)/(1-\bar r)\to\chi k^2(1+o(1))\).

(c) Since \(\pi_2\propto\sqrt s\), \(n(s)=2\) for every
\(s\ge s_{\min}\) whenever \(n(s_{\min})=2\). If
\(n(s_{\min})\le1\), then \(W-2k\ge\lambda s_{\min}/3-k\gg k^2\) at
\(s_{\min}\). Otherwise \(\Delta\ge\Delta^*(s_{\min})\), and at
\(s=S\) the excess is
\(\lambda S f_2\ge\lambda S\nu\Delta^*(s_{\min})(1-o(1))/(1-\bar r)=\chi k^2(S/s_{\min})(1-o(1))\).
Taking \(\Delta\) slightly above \(\Delta^*(s_{\min})\) gives an
excess of at most \(\chi k^2(s/s_{\min})(1+o(1))\) for all \(s\).

(d) Parametrize \(\pi_2=\theta k\) with \(\theta\in[0,1]\), that is
\(\Delta=\theta^2k^2/(B^2s)\). Then
\(\lambda sf_2=\chi k^2\theta^2(1+o(1))\), and the cost of the
transfers is \(2\mu(k-\pi_2+\varepsilon_k)=2\mu k(1-\theta)+o(k^2)\),
with \(\varepsilon_k=0\) under (T1). Minimizing
\(\chi k^2\theta^2+2\mu k(1-\theta)\) over \(\theta\in[0,1]\): the
stationary point is \(\theta=\mu/(\chi k)\) with value
\(2\mu k-\mu^2/\chi\), admissible if and only if \(\mu<\chi k\);
otherwise \(\theta=1\) with value \(\chi k^2\). The pure subsidy is
\(\theta=0\). For a common clock the worst case of delay is
\(\chi k^2S/s_{\min}\) by (c), which is below \(2\mu k\) if and only
if \(\mu>\chi kS/(2s_{\min})\). If only the second buyer were paid,
the first would anticipate \(n=2\), earn \(\pi_2-k<0\), and stay out.

(e) For \(n\ge3\), \(W\ge3k>2k+\chi k^2(1+o(1))\) for small \(k\), so
any region with \(n\ge3\) is dominated and the bounds of (b) are
unchanged.
\end{proof}

\paragraph{Remark (global comparative statics in the interval).}
Theorem~DR5 is local in \(k\). Appendix~\ref{app:delta_cs} gives the
global picture for the one-lot economy with observable entry. The
monopoly rent \(\pi_1(\Delta)\) is strictly decreasing in \(\Delta\),
every oligopoly rent \(\pi_n(\Delta)\), \(n\ge2\), is strictly unimodal
with its peak at \(\nu\Delta<\tfrac12\), and every fixed-count error
\(f_n(e^{-\nu\Delta})\), \(n\ge1\), is strictly increasing in \(\Delta\)
(Theorem~\ref{cs:thm:rent-shape}, Lemma~\ref{cs:lem:fn-mono}). A longer
interval therefore raises the error whenever the number of insiders
does not rise, and lowers it when a sole insider is joined by a second
and the new interval satisfies \(\nu\Delta\le0.2447\ldots\)
(Theorem~\ref{cs:thm:cs}). The count, the noise scale and all rent
curves are identified from moments observed before the change, which
yields sets of markets on which the sign is known in advance
(Theorems~\ref{cs:thm:ident} and~\ref{cs:thm:filter}). Two orderings of
constants in these statements are interval-certified
(Remark~\ref{cs:rem:constants}).

\paragraph{Remark (numerical complements to DR5).}
The following are numerical and carry no proof, except where a reference is given. (i) Delay is better
than fast trading if and only if
\(\lambda s(\tfrac13-f_2(\Delta^*))>k\), which fails above a
break-even cost \(k_c<\lambda s/3\); for \(\lambda=\nu=\sigma=s=1\),
\(k_c=0.1868\). For \(k\ge0.204\sqrt s\), the maximum of \(\pi_2\)
over \(\Delta\), no clock induces duplication; this part is proved
(Theorem~\ref{cs:thm:rent-shape} and Remark~\ref{cs:rem:constants}:
\(\pi_2\) is strictly unimodal in \(\Delta\) with maximum
\(0.2883136504\ldots\,G_{\max}\) at \(\nu\Delta=0.1874864981\ldots\)). The statement that the
first-order benchmark \(2k\) is attained up to \(O(k^2)\) is thus a
statement for \(k\) below \(0.187\) in the unit economy. (ii) Under
symmetric mixing instead of sequential entry, at \(\Delta\to0\) and
with \(G=G_{\max}\),
\[
 W-2k=\lambda s\Bigl[\tfrac23\tfrac kG+\tfrac13\bigl(\tfrac kG\bigr)^2\Bigr]-\frac{2k^2}G ,
\]
so the loss of fast trading is first order in \(k\) and the gain from
delay is approximately \(\tfrac{2\lambda s}{3G}k\); the minimum over
\(\Delta\) is still at the corner \(\Delta^*\) with coefficient
\(\chi\). The case for delay is therefore much weaker under mixing
than under sequential entry. (iii) With three potential buyers the
symmetric mixed equilibrium has no clock that pins the count at two,
while sequential entry has the clock window
\((\Delta^*,\Delta_3^*)\) with \(\Delta_3^*=k^2/(b_3^2s)\). (iv) Under
hidden entry the pure one-entrant profile loses its stability window
in the fast-trading regime, and for mixed hidden entry in the dynamic auction only bounds and
existence in a capped strategy class are proved, and existence without
a cap only for one potential insider and a single auction
(Appendix~\ref{app:hidden_entry}). A welfare statement that includes a waiting cost is
not made.

\section{Reading and relation to the literature}\label{sec:dr-lit}

\paragraph{Remark (what the reversal says about the laws).}
Law I bounds the price error carried by purchased information from
below by twice the expenditure over aggregate tolerance; in its
pointwise form it requires date-by-date separable purchase rights, and
under irreversible exit it holds in time-integrated form. The
strategic law says that with observed pure or sequential entry a
vanishing cost brings in one insider and no more when trading is fast,
so the error mass does not fall with \(k\). Disclosure reversal is the
comparative statics of these laws in the two variables that a
regulator or an exchange controls: the precision of a public report
and the clock of the auction. First, the one-insider regime produces a
discontinuity in the level of the terminal error, of size up to one
third of the prior variance when \(k\to0\) (Theorem DR1) and up to two
thirds over all parameters (Theorem DR6). Second, the discontinuity
belongs to an entry institution: it is present under coordinated or
sequential entry and absent under symmetric independent mixing
(Theorems DR3 and DR4). Third, an exchange can undo it by slowing
trading: an interval of order \(k^2\) induces duplication and attains
the planner benchmark \(2k\) up to \(O(k^2)\) (Theorem DR5), while
fast trading leaves a strictly positive welfare loss under sequential
entry.

\paragraph{Remark (what is known and what is added).}
That public information can crowd out private acquisition, and that
the entry count is a step function of public news, is known
(\citealp{verrecchia1982}; \citealp[Section~2, Propositions~5 and~6 and footnotes~12 to~15]{fosterviswanathan1993}). The opposite sign, crowding in, is
also known (\citealp{aoyagi2025}; \citealp{banerjeebreondrish2022} for a single
trader). Crowding out of private acquisition by disclosure is also
analyzed by \citet{goldsteinyang2019} in competitive markets.
\citet{holdensubrahmanyam1992} obtain immediate revelation in the limit of linear equilibria as
\(\Delta\to0\) for a fixed number \(N\ge2\) of informed traders, which
is the input \(f_2=O(\Delta)\). The limit \(f_1\to\tfrac13\) is the
random-deadline monopoly limit. To our knowledge, on the basis of the
statements and not the proofs of the cited papers, the following are
not in the literature: the bounds \(\tfrac13\) (under \(k\to0\)) and
\(\tfrac23\) (unrestricted, with non-attainment) on the terminal
forecast loss from a Blackwell-improved report, where the one-period
equations of \citet{fosterviswanathan1993} imply \(\tfrac16\) and
\(\tfrac12\); the joint limit \(k,\Delta\to0\) with the moving
threshold \(s_2=(k/b_2)^2\); the interval \(\Delta\sim k^2\) as a
design variable; and the contrast between \(\tfrac13\) and \(0\) for
coordinated and independent entry in the same limit. The last is
anticipated qualitatively by \citet[footnote~15]{fosterviswanathan1993} and by \citet{morrisonvulkan2005}. \citet{banerjeebreondrish2020,banerjeebreondrish2022} support the necessity of observable entry for a single strategic
trader with a timing option and leave entry competition open.

\paragraph{Economic consequence.}
The monopoly window identifies the return that matters for rapid
price discovery, namely the return to duplicating research. Faster
auctions can eliminate that return while leaving the first buyer
profitable. This explains why reducing acquisition costs before
accelerating trading can yield a different limiting error from
reversing the order. Under sequential entry the largest disclosure
loss occurs in the limit at the exit of the last buyer. Its supremum
of two thirds of prior variance quantifies the information that
trading would have supplied in the absence of that exit. A designer
comparing reports must therefore account for which purchases remain
profitable under each report and how entry is coordinated.

\chapter[Law IV. The fold and the cost of trading capacity]{Law IV. A maximal fixed charge and the collapse of informed trading}
\label{sec:cap}

Informed trading has overheads: desks, data, compliance, the cost of
being in the market at all. They are paid out of trading revenue, and
revenue is bounded by the rate at which a Bayesian price can absorb
information. Law IV is the consequence of these two facts. The
aggregate fixed charge that informed trading can carry has a finite
least upper bound. Below it prices are informative. Above it informed
trading stops altogether and the pricing-error variance jumps to the
unconditional variance $V_0$ of the fundamental. The loss of efficiency
is discontinuous in the cost that causes it. In every capacity contract
that is solved in this book the market sits on a fold at the threshold:
the efficient and the inefficient solvent states merge there. For
contracts that are not solved the jump is proved and the fold is not.

\paragraph{The robust statement.}
For every nonanticipating strategy and every way of paying for trading
capacity, the surplus $\Pi$ at pricing-error variance $V$ satisfies
\[
 \Pi\le c(V)=\sigma_z\sqrt{\Sigma-2aV},
 \qquad\text{so that solvency at }F\text{ forces}\qquad
 V\le V_0\Bigl(1-\frac{F^2}{\sigma_z^2\Sigma}\Bigr).
\]
An active market is therefore never close to the inactive one. If $\mathfrak F$ denotes the largest sustainable charge under a given
capacity contract, the transition at $\mathfrak F$ is a jump of at
least $V_0\mathfrak F^2/(\sigma_z^2\Sigma)$
(Theorem~\ref{la:thm:univ}, and without any filter-regularity or
average-convergence hypothesis for rules of linear growth,
Theorems~\ref{rc:thm:univ} and~\ref{rc:thm:delay}). The argument uses the innovations identity
and nothing about the cost of capacity. With capacity rented at rate
$k$ and committed in advance the picture is exact: the surplus envelope
is $\Phi(V)=c(V)(1-\sqrt{2k/V})$, it has a single interior maximum at
the variance $V_1$ given by the cubic $V_1^3=2kV_0^2$, the threshold is
$\mathfrak F=F_c=\sigma_z\sqrt\Sigma\,(1-V_1/V_0)^{3/2}$, the two
solvent branches are
$V_\pm(F)=V_1\pm\sqrt{2(F_c-F)/|\Phi''(V_1)|}+O(F_c-F)$, and the jump is
$V_0-V_1$.

\paragraph{How robust.}
The fold survives every change of the capacity contract examined in
this book. Capacity schedules committed in advance, with or without
adjustment costs, leave $F_c$, $V_1$ and the jump unchanged
(Theorem~\ref{dy:thm:hjb}). Convex rent changes the exponent of the
peak law and keeps the fold (Theorem~\ref{dy:thm:static}). Capacity
rented on demand, after the trader has seen the pricing error, raises
the threshold and keeps the fold: exactly, with $k$ replaced by
$2k/\pi$, for all strategies whose posterior has a deterministic shape
(Theorem~\ref{la:thm:gauss}), and by computation for threshold
strategies (Numerical result~\ref{la:num:filter}). For strategies
outside these classes the value of the threshold is not known; what is
proved for them is the bound of the preceding paragraph.

\paragraph{The contract-specific statement.}
The same envelope vanishes at $V=2k$, so with constant committed
capacity no solvent market has a pricing-error variance below $2k$, and
free entry drives the variance down to this value. This floor is a
property of the contract and should be read as such. It becomes
$4k/\pi$ or $2k/3$ when capacity is rented on demand
(Theorems~\ref{dy:thm:sc} and~\ref{la:thm:env}), it splits in two under
convex rent, and it disappears for the time-averaged variance when
capacity can be scheduled in public bursts
(Theorem~\ref{dy:thm:frontier}, and for capacity on demand with $a>0$
through periodic Gaussian linear bursts achieving $V=F/\ell_G+O(F^2)$,
Theorem~\ref{gf:thm:zero}). No positive floor holds across all
privately adapted strategies once public burst schedules are admitted
(Corollary~\ref{gf:cor:nocert}). The schedule can be replaced by a rule
that reads its phase from the order flow
(Theorem~\ref{cl:thm:clockless}), and random posterior shapes do improve
on the linear slope $1/\ell_G$: privately randomised decoy profiles
attain $V\le CF/\sqrt{\ln(1/F)}$ (Corollary~\ref{cl:cor:o2}) and, with
exact push retraction for every $a\ge0$, $V\le CF/\ln(1/F)$
(Corollary~\ref{df:cor:log}), though no decoy profile is an equilibrium
of the capacity game (Corollary~\ref{df:cor:silent},
Theorem~\ref{df:thm:coin}). If the game with capacity on demand has an
equilibrium, its surplus is bounded below by an explicit positive
constant and its price is not linear with constant impact
(Section~\ref{ef:sec}); no such equilibrium is known. Whether memoryless
rules have a positive floor, and whether $F/\ln(1/F)$ is the lower bound
for all privately adapted profiles, remain open
(Sections~\ref{cl:sec:open}, \ref{df:sec:open}
and~\ref{ef:sec:open}). The chapter therefore states the
threshold and the collapse first, as the law, and the floor second, as
its sharpest form under one contract.

\paragraph{Order of the chapter.}
(1) Surplus available to finance entry: the envelope $\Phi$ and the
bound $\Pi\le c(V)$. (2) The fold: $V_1$, $F_c$, the two branches and
the jump. (3) Competition and entry: the staircase $\pi_N$, with the
limit $V_N\downarrow2k$ presented as the committed-capacity floor.
(4) Stealth of the order flow and the slope mandate. (5) Variable
capacity: what moves the floor and what does not move the fold.
(6) Comparison with \citet{cetin2025}. Law II takes the aggregate
tolerance of informed traders as given; from here on capacity is
rented at a positive rate, so the surplus earned on the pricing error
must cover rent, execution cost and any fixed participation charge.

\section{The surplus available to finance entry}

\paragraph{Definition (market and technology).}
The fundamental $\mu$ and cumulative public order flow $Q$ satisfy
\[
 d\mu_t=-a\mu_t\,dt+dM_t,\qquad
 dQ_t=x_t\,dt+\sigma_z\,dW_t,\qquad x_t=\sum_{i=1}^N x_{i,t}.
\]
Here $a\ge0$, $\sigma_z>0$, $Q_0=0$, and $M$ is a square-integrable
martingale with predictable bracket $\Sigma t$, $\Sigma>0$.
The Brownian motion $W$ is independent of $(\mu_0,M)$.
Write $\mathcal Q_t$ for the augmented observation filtration and set
\[
 p_t=E[\mu_t\mid\mathcal Q_t],\quad e_t=\mu_t-p_t,\quad
 v_t=E[e_t^2\mid\mathcal Q_t],\quad c_t=E[x_te_t\mid\mathcal Q_t].
\]
Insider $i$ rents constant capacity $T_i>0$ at rate $kT_i$, $k>0$,
and pays $x_{i,t}^2/(2T_i)$ for execution. Let $T=\sum_iT_i$.
The fixed participation charge is $f\ge0$ per insider per unit time,
so the aggregate charge is $F=Nf$. Inactivity costs zero.

\paragraph{Assumption (information and averaging).}
The initial second moment is finite. Rates are progressive and locally
square integrable in time and expectation in a filtration preserving
the driving martingales. Assume the innovations representation for the
conditional mean. For $\langle Z\rangle_H=H^{-1}E\int_0^H Z_t\,dt$ put
\[
 V_H=\langle e^2\rangle_H,\quad m_H=\langle xe\rangle_H,\quad
 \Pi_H=m_H-\sum_i\frac{\langle x_i^2\rangle_H}{2T_i}-kT .
\]
Denote finite limits by $V,m,\Pi$. Solvency means $\Pi\ge F$.
Assume $E[e_H^2]/H\to0$ when $a=0$. For $a>0$ this follows from
$E[e_H^2]\le E[\mu_H^2]\le\max\{E[\mu_0^2],\Sigma/(2a)\}$.

\paragraph{Theorem CAP (rented-capacity envelope).}
Write $A(V)=\Sigma-2aV$, $c(V)=\sigma_z\sqrt{A(V)}$ and
$V_0=\Sigma/(2a)$ for $a>0$, with $V_0=\infty$ for $a=0$.
Every solvent active profile with constant capacities for which the
limits $V,m,\Pi$ exist satisfies
\[
 2k\le V<V_0,\qquad
 F\le\Pi\le\Phi(V):=c(V)\left(1-\sqrt{2k/V}\right).
\]
The bound holds without Gaussianity. In the Gaussian market with
informed observation of $\mu$, every finite variance in this interval
admits a profile earning $\Phi(V)$.

\paragraph{Proof.}
With $\widehat x_t=E[x_t\mid\mathcal Q_t]$, the innovations theorem gives
$dI_t=(dQ_t-\widehat x_t\,dt)/\sigma_z$ and
$dp_t=-ap_t\,dt+(c_t/\sigma_z)\,dI_t$.
Subtract the second-moment equation for $p$ from that for $\mu$.
Orthogonality of $e_t$ to $p_t$ yields
\[
 \langle c^2\rangle_H=\sigma_z^2
 \left(A(V_H)+\frac{E[e_0^2]-E[e_H^2]}{H}\right),\qquad
 m_H=\langle c\rangle_H\le\sqrt{\langle c^2\rangle_H}.
\]
For $V_H>0$ the exact cost decomposition is
\[
 \sum_i\frac{\langle x_i^2\rangle_H}{2T_i}
 =\frac{m_H^2}{2TV_H}
 +\sum_i\frac{1}{2T_i}
 \left\langle\left(x_i-\frac{T_i m_H}{TV_H}e\right)^2\right\rangle_H .
\]
Solvency forces $m\ge kT>0$, hence $V>0$: by Cauchy--Schwarz
across insiders,
$\langle x^2\rangle_H/(2T)\le\sum_i\langle x_i^2\rangle_H/(2T_i)
=m_H-kT-\Pi_H$, so the average execution cost is bounded along a solvent
profile, and $m_H^2\le\langle x^2\rangle_HV_H$. Thus $0<m\le c(V)$ and
\[
 \Pi\le m-\frac{m^2}{2TV}-kT
 \le m(1-\sqrt{2k/V}).
\]
The second inequality minimizes the sum of rent and execution cost.
Its right side must be nonnegative, giving the claim.
For attainment choose
\[
 b=c(V)/V,\qquad T^*(V)=c(V)/\sqrt{2kV},\qquad
 x_i=(T_i/T^*(V))b e,\qquad \sum_iT_i=T^*(V).
\]
The Gaussian filtering equation $\dot v=\Sigma-2av-b^2v^2/\sigma_z^2$
has stable root $V$. Both cost inequalities bind there.
\hfill$\square$

\paragraph{Remark (rigidity).}
At stationary equality with $V>2k$, equality in the innovations bound
forces $c_t=c(V)$ almost everywhere. The cost identity forces
$x_i=b_i e$ with \emph{equal ratios} $b_i/T_i=b/T^*(V)$.
Consequently $c_t=bv_t$ and $v_t=V$. Under average equality the same
squares vanish in the limit, allowing finite transients. At $F=\Phi(V)>0$
the separate execution-cost bound loses exactly
\[
 V-\frac{2(F+kT^*)}{T^*}
 =\frac{(T^*V-c(V))^2}{(T^*)^2V}>0,\qquad T^*=T^*(V).
\]

\section{Cubic scaling and the fold}

\paragraph{Definition (fixed-cost threshold).}
Suppose $\Sigma>4ak$ and $a>0$. Define the competitive limit
$V_\infty=2k$, the peak variance $V_1$ and the maximal sustainable
aggregate fixed charge $F_c$ by
\[
 V_1=(V_0^2V_\infty)^{1/3},\qquad
 F_c=\Phi(V_1)=\sigma_z\sqrt{\Sigma}\,(1-V_1/V_0)^{3/2}.
\]
For $0\le F\le F_c$ let $v^*(F)$ be the smallest solution of
$\Phi(V)=F$ on $[2k,V_0]$, using the continuous endpoint value.

\paragraph{Theorem (active set and collapse).}
Let $a>0$ and $\Sigma>4ak$. In the Gaussian market the solvent active variances at zero charge are
$[2k,V_0)$. For $0<F<F_c$ they form the closed interval
$[V_-(F),V_+(F)]$ between the two roots, with $V_-=v^*$.
At $F_c$ only $V_1$ remains active and ties inactivity.
For $F>F_c$ only inactivity is solvent. Selecting activity at equality
gives a jump of $V_0-V_1$ in the minimum solvent variance as $F$ crosses
$F_c$, where $V_0=\Sigma/(2a)$ is the stationary variance of $\mu$, that
is, the pricing error under inactivity.

\paragraph{Proof.}
Differentiation gives
\[
 \Phi'(V)=\frac{\sigma_z}{2\sqrt{A(V)}}
 \left(\frac{\Sigma\sqrt{2k}}{V^{3/2}}-2a\right).
\]
The bracket decreases through zero at $V_1$, where
$\sqrt{2k/V_1}=V_1/V_0$. This gives the cubic identity and the stated
threshold. Since $\Phi''(V_1)=-3a\sigma_z/(2V_1\sqrt{A(V_1)})<0$,
Taylor expansion gives the fold
\[
 V_\pm(F)=V_1\pm\sqrt{\frac{2(F_c-F)}{-\Phi''(V_1)}}+O(F_c-F).
\]
The envelope is attainable on its active domain. At $V_0$ gross revenue
cannot be positive, while any positive capacity incurs rent.
\hfill$\square$

\paragraph{Remark (boundary regimes).}
If $\Sigma\le4ak$ the active interval is empty. For $a=0$ the threshold
$F_c=\sigma_z\sqrt{\Sigma}$ is an unattained supremum. Inverting the
increasing envelope gives $v^*(F)=2k/(1-F/F_c)^2$ for $0\le F<F_c$.
Every finite $V\ge v^*(F)$ is feasible in the Gaussian market.
No finite variance covers $F\ge F_c$.

\section{Strategic capacity and public order flow}

\paragraph{Assumption (linear game).}
In the Gaussian market, insiders simultaneously choose constant,
privately committed capacities and stationary linear rates $x_i=b_i e$.
Each maximizes average profit holding rivals' feedback rules and the
price rule $dp=-ap\,dt+\lambda\,dQ$ fixed. The market maker prices
competitively on the equilibrium path. Entry costs are sunk for incumbents.

\paragraph{Theorem (competition and entry).}
For $\Sigma>4ak$, the unique positive stable linear equilibrium for
$N\ge1$ ($N\ge2$ if $a=0$) is symmetric. Define $q(V)=A(V)/V$.
Its variance $V_N$ solves
\[
 \sqrt{V_N/(2k)}-1=\frac{q(V_N)}{2[Na+(N-1)q(V_N)]}.
\]
At $V=V_N$, $b_i=c(V)/(NV)$, $\lambda=c(V)/\sigma_z^2$,
$T_i=b_i\sqrt{V/(2k)}$ and operating profit per insider is
$\pi_N=\Phi(V_N)/N$. Moreover $V_N\downarrow2k$.

\paragraph{Proof.}
Set $d_i=a+\lambda\sum_{j\ne i}b_j$ and $D=\Sigma+\lambda^2\sigma_z^2$.
A deviation to slope $z\ge0$ gives variance $U=D/[2(d_i+\lambda z)]$
when stable. Optimizing capacity gives $z(U-\sqrt{2kU})$.
For $d_i>0$ its derivative is
\[
 \frac{U}{d_i+\lambda z}
 \left[d_i-(d_i+\lambda z/2)\sqrt{2k/U}\right].
\]
The bracket decreases strictly, so an interior zero is the unique
maximum. At equilibrium $\lambda\sum_i b_i=q(V)$ by filtering.
Thus $\sqrt{V/(2k)}-1=\lambda b_i/(2d_i)$ for every insider.
Since $d_i=a+q(V)-\lambda b_i$, all slopes coincide. A silent incumbent
can earn positive marginal surplus at $V>2k$. The scalar equation has
an increasing left side and nonincreasing right side with opposite
endpoint rankings. Its right side decreases in $N$ and is bounded by
$1/(2N-2)$ for $N>1$. Substitution gives profit and the limit.
For Brownian monopoly $d_1=0$ and optimized profit increases as
$z\downarrow0$, with no stable maximizer.
\hfill$\square$

\paragraph{Remark (optimality against general adapted rates).}
Although the equilibrium class restricts rivals to stationary linear
rules $x_j=b_j e$ and pricing to $dp_t=-ap_t\,dt+\lambda\,dQ_t$, each
insider's equilibrium strategy is optimal among \emph{all} locally
square-integrable $(\mu,Q)$-adapted order rates $x_{i,t}$ (satisfying
$E\int_0^H x_{i,t}^2\,dt<\infty$ for every $H$) and constant private
capacities $T>0$, or inactivity, whenever $d_i=a+\lambda\sum_{j\ne i}b_j>0$
($N\ge1$ for $a>0$, and $N\ge2$ for $a=0$). Indeed,
$de_t=-(d_i e_t+\lambda x_{i,t})\,dt+dM_t-\lambda\sigma_z\,dW_t$ has
martingale bracket $D\,dt$, and with
$h=[(T\lambda+d_i)-\sqrt{d_i^2+2d_iT\lambda}]/(2T\lambda^2)>0$ and
$z_T=T(1-2\lambda h)>0$ one has $T(1-2\lambda h)^2=4hd_i$, so It\^o's
formula gives
$(x_{i,t}e_t-x_{i,t}^2/(2T))\,dt+d(he_t^2)
=(hD-(x_{i,t}-z_Te_t)^2/(2T))\,dt+2he_t(dM_t-\lambda\sigma_z\,dW_t)$
(the $s=0$ case of Lemma~\ref{jt:lem:br} in Chapter~\ref{ch:joint}).
Averaging on $[0,H]$ bounds the $\limsup$ payoff at capacity $T$ by
$hD-kT=\max_{z\ge0}\{zU(z)-z^2U(z)/(2T)-kT\}$, attained by
$x_{i,t}=z_T e_t$. Section~\ref{mod:ad} gives the complete argument and its extensions:
an exact formula for the loss of every other adapted order rate, also
for an $\mathcal F_0$-measurable random capacity
(Theorem~\ref{ad:thm:A}); the same bound for every deterministic
capacity schedule committed at time zero (Theorem~\ref{ad:thm:B}); and
the resulting statement that the equilibrium profile is a Nash
equilibrium against all adapted order rates and the only stationary
linear one (Corollary~\ref{ad:cor:nash}). The proofs use second moments
only and hold for a fundamental driven by any square-integrable
martingale with bracket $\Sigma t$; the equilibrium statement is for
the Gaussian market. Commitment of capacity is
necessary: a capacity that reacts to the current pricing error,
$T_t=|x_t|/\sqrt{2k}$, leaves order flow and price unchanged and raises
the payoff by $(1-\sqrt{2/\pi})\,b_i\sqrt{2kV_N}$
(Proposition~\ref{ad:prop:reactive}; compare
Theorem~\ref{dy:thm:sc}). Equilibria outside the stationary linear
class are not excluded.

\paragraph{Corollary (entry staircase).}
For $a>0$ the monopoly equation gives $V_1^3=2kV_0^2$ and $\pi_1=F_c$.
Since $\Phi$ increases up to $V_1$, the $\pi_N$ decrease strictly to zero.
With entry at indifference, $\pi_{N+1}<f\le\pi_N$ selects $N$ and
$V_N\ge v^*(Nf)$, with equality precisely at $f=\pi_N$.
For $a=0$, substitution gives
\[
 V_N=2k\left(1+\frac1{2N-2}\right)^2,\qquad
 \pi_N=\frac{\sigma_z\sqrt{\Sigma}}{N(2N-1)}\quad(N\ge2).
\]
The largest stationary entry charge is then $\pi_2=F_c/6$.

\paragraph{Remark (observed capacities, welfare, several assets).}
If capacities are observed before trading, the continuation equilibrium
is unique, and for $a=0$ the symmetric equilibrium of the capacity stage
has variance $V_N\,[1+1/(2N(N-1))]$ and profit
$\sigma_z\sqrt\Sigma/(2N^2-2N+1)$ per insider, above $\pi_N$
(Theorems~\ref{ca:thm:cont} and~\ref{ca:thm:obs}). Welfare thresholds for
a rescue at the fold $F_c$ are in Section~\ref{ca:sec:welfare}. With
several correlated assets no asset earns more than $F_c$, and a collapse
spreads through shared costs but not through correlation alone
(Section~\ref{ca:sec:multi}).

\paragraph{Theorem A (fixed-capacity order-flow stealth).}
Fix capacities and let $x_t=b_t e_t$ with publicly predictable slope
and admissible rate. In each model use its own Bayesian price.
For any two such models with common $\sigma_z$, let $P_1^Q,P_2^Q$
be their laws on the public order-flow path alone over $[0,H]$.
One model may have zero informed flow. Then
\[
 D_{\rm KL}(P_1^Q\Vert P_2^Q)=
 \|P_1^Q-P_2^Q\|_{\rm TV}=0 .
\]

\paragraph{Proof.}
Conditional centering gives $\widehat x_t=b_t E[e_t\mid\mathcal Q_t]=0$.
Hence $Q/\sigma_z$ is the innovations Brownian motion under each law.
Both path measures are the same scaled Wiener measure.
\hfill$\square$

\paragraph{Remark.}
\citet{kyle1985} supplies the strategic trading model with noise orders.
\citet{back1992} develops continuous-time inconspicuous trading.
The path-law equality follows from the filtering innovations theorem
and L\'evy's characterization. Fixed capacity alone does not center
arbitrary orders. Observing prices can reveal the pricing coefficient
through $[p,Q]_H=\lambda\sigma_z^2H$ for constant impact.
A deviation against a frozen price rule can also destroy centering.

\paragraph{Corollary (a slope mandate).}
Let $a>0$, $N=1$, $0<f<F_c$, $v=v^*(f)$ and $\bar b=c(v)/v$.
A verifiable lower bound $b\ge\bar b$ and a positive transfer conditional
on compliance implement $v$ in the linear game.

\paragraph{Proof.}
At impact $\lambda=c(v)/\sigma_z^2$ the derivative bracket in the
equilibrium proof is negative at $\bar b$ since $v<V_1$ implies
$\sqrt{v/(2k)}-1<q(v)/(2a)$. It stays negative above the mandate.
The unique optimum earns $f$ before the fixed charge. The transfer
breaks the participation tie. Any larger Bayesian slope gives smaller
variance by the filtering equation and cannot be an interior monopoly
optimum, which would require $V_1$. Public flow alone cannot verify
the constraint across Bayesian models.
\hfill$\square$

\section{A continuum bound for variable capacity}\label{sec:cap-continuum}

\paragraph{Definition (two optimizations).}
Allow the capacity to vary in $[0,B]$. At variance $V>0$ and information
rate $y\ge0$, define
\[
 g_V(y)=\sup_{0<T\le B}
 \left\{\sigma_z\sqrt y-kT-\frac{\sigma_z^2 y}{2TV}\right\},
 \qquad h_V=\operatorname{conc}_y g_V ,
\]
where $\operatorname{conc}$ denotes the least concave majorant.
Zero capacity is available at $y=0$. On $A(V)>0$ set $\mathsf H_B(V)=h_V(A(V))$.
The two concavifications, in $y$ and subsequently in $V$, allow
different information rates at a given variance and different variances
at a given mean, respectively.

\paragraph{Lemma (rate envelope).}
Put $r=2k$, $y_0=rVB^2/\sigma_z^2$, $y_c=r^2B^2/\sigma_z^2$ and
$g_0=\sigma_z^2/(2rB)$. Then
\[
 g_V(y)=
 \begin{cases}
 \sigma_z\sqrt y(1-\sqrt{r/V}),&y\le y_0,\\
 \sigma_z\sqrt y-kB-\sigma_z^2y/(2BV),&y>y_0 .
 \end{cases}
\]
For $V\ge r$, $h_V=g_V$. For $V<r$, replace $g_V$ on $[0,y_c]$
by $g_0(1-r/V)y$.

\paragraph{Proof.}
The optimizing capacity is $\min\{B,\sigma_z\sqrt{y/(rV)}\}$.
The two branches join with matching derivatives. Below $r$ the first
branch is convex and $y_c>y_0$. The line from the origin tangent to
the capped branch touches at $y_c$ and dominates the first branch
by convexity. Any concave majorant dominates this chord.
\hfill$\square$

\paragraph{Assumption (benchmark).}
Take $\sigma_z=\Sigma=1$, $a=1/4$, $k=1/10$ and
$4.7434165\le B\le9$. Write $\eta=1/B$. On the branches containing
the two contact points define
\[
 \mathsf H_l(V)=g_0(1-r/V)A(V),\qquad \mathsf H_i(V)=\Phi(V).
\]
Let $L_B(V)=d_B+\ell_B V$ be their common tangent at $u_B<r<w_B$,
so $\mathsf H_l'(u_B)=\mathsf H_i'(w_B)=\ell_B$ and
$\mathsf H_l(u_B)-\ell_Bu_B=\mathsf H_i(w_B)-\ell_Bw_B=d_B$.
Here $A(u_B)\le y_c$ and $A(w_B)\le y_0(w_B)$.
For $r\le V<2$ define
\[
 q_i(V)=\frac{1-\sqrt{r/V}}{2\sqrt{A(V)}},\qquad
 \gamma(V,B)=q_i(V)+\frac{\eta}{2V}.
\]

\paragraph{Theorem (two-dimensional continuum).}
At the benchmark parameters, and for every $B$ in the benchmark
interval, there is an increasing concave
$C^1$ function $G_B$ on $(0,\infty)$ such that, for every $V>0$,
\[
 R_B(V):=\sup_{y\ge0}\{g_V(y)+
 (G_B'(V)-\eta/(2V))(A(V)-y)\}\le L_B(V).
\]
Equality holds at $u_B,w_B$. Consequently $L_B$ coincides with
$\operatorname{conc}_V \mathsf H_B$ on $[u_B,w_B]$. The existence of $G_B$ is confined to these parameter values, and its
proof is computer-assisted. The consequence $\mathsf H_B\le L_B$, with $L_B$
equal to $\operatorname{conc}_V\mathsf H_B$ on $[u_B,w_B]$, holds for all
$(\sigma_z,\Sigma,a,k)$ with $\Sigma>4ak$ and every $B>c(2k)/(2k)$ by
an analytic argument (Theorem~\ref{fr2:T:conc}); the benchmark lower
limit is this threshold, $\sqrt{22.5}$. The problem depends on the
parameters only through $\theta=4ak/\Sigma$ and
$\beta=2kB/(\sigma_z\sqrt\Sigma)$, so with entropy coefficient
$\sigma_z^2/B$ the theorem holds for every market with $\theta=1/10$
and $0.9486833\le\beta\le1.8$ (Proposition~\ref{fr2:P:scale}).

\paragraph{Proof (analytic reduction and interval bounds).}
For $B\le8.5$ let $z_B$ be the first minimum of $\gamma$ to the
right of $r$. Take $G_B'=g_0$ up to $r$, then $\gamma$ up to $z_B$,
then $\gamma(z_B,B)$. For $8.5\le B\le9$ use $g_0$ up to $r$,
the affine interpolant from $(r,g_0)$ to $(w_B,\gamma(w_B,B))$,
and the constant $\gamma(w_B,B)$ thereafter. Either choice works
at the common endpoint.

For $g=G_B'(V)$ put $q=g-\eta/(2V)$.
Maximizing the two quadratics in $\sqrt y$ gives $R_B=qA+\Psi$.
The capped candidate is $\Psi_c=1/(4g)-kB$ and the interior candidate
is $\Psi_i=(1-\sqrt{r/V})^2/(4q)$ when $q>0$ and $V>r$.
Each vertex is restricted to its own branch, with zero also available.
For $V\le r$ the choice $g=g_0$ gives $\Psi=0$, so $R_B=\mathsf H_l$
and $\mathsf H_l''=-4kg_0\Sigma/V^3<0$. On the direct middle segment
$q=q_i$ gives $R_B=\mathsf H_i$. Both contact equalities follow by tangency.

The following outward-rounded bounds use 50 decimal digits and
inclusive intervals in $B$ and $V$. The common tangent is enclosed
by matching the intercepts at equal slope. Their difference has
slope derivative $w_B-u_B>0$. Differentiating the contacts gives
$\ell_B'<0$ and $\partial_B L_B(V)=(V-w_B)\ell_B'$.
This selects the lower endpoint of a cap interval for a lower bound
on $L_B$ to the left of both contacts $w_B$, and the upper endpoint
to the right. Write $E=R_B-L_B$.

On 53 contiguous cap intervals up to $8.5$, $w_B<z_B\le0.484953$,
$\gamma(z_B,B)\ge0.291532$ and $\mathsf H_i''\le-1.976501$ on $[r,0.5]$.
The identities $\partial_B\gamma_V=1/(2B^2V^2)$ and
$\partial_B\gamma_{VV}=-1/(B^2V^3)$ reduce the derivative bounds to
right endpoints. Before the enclosing interval of the minimum,
$\gamma_V\le-2.14\times10^{-5}$, and within it $\gamma_{VV}\ge0.468$.
Thus the marginal decreases to its minimum. The constant tail has
$E\le-5.32\times10^{-9}$.

On 83 contiguous cap intervals from $8.5$ to $9$,
$g_0-\gamma(w_B,B)\ge2\times10^{-6}$ and $\gamma(w_B,B)>0$.
On the affine segment the identity
\[
 q=(V-r)\left[\frac{\eta}{2r}
 \left(\frac1V-\frac1{w_B-r}\right)
 +\frac{\gamma(w_B,B)}{w_B-r}\right]
\]
cancels the apparent singularity in $\Psi_i$ at $r$.
Near $w_B$ the excess over $\mathsf H_i$ on the interior branch equals
$A(V)(q-q_i)^2/q$. On strips of width $0.012$ on either side,
the mean value bound for this excess divided by the quadratic
Taylor lower bound for $L_B-\mathsf H_i$ is at most $0.01752$ on the left
and $0.00849$ on the right, with the ratio taken by limit at contact.
The remaining bridge and tail bounds are respectively
$E\le-1.35\times10^{-8}$ and $E\le-2.21\times10^{-8}$.
For either constant tail, $q$ eventually exceeds half its positive
limit, $\Psi$ is bounded and $A=1-V/2$, giving a finite cutoff
beyond which $E\le-1$. The compact bounds comprise 150,804
two-dimensional subdivisions and 765 one-dimensional subdivisions.

Integrating either continuous nonincreasing positive marginal gives
the asserted $G_B$. Taking the concave majorant in $y$ preserves an
affine upper bound, hence $\mathsf H_B\le L_B$ wherever $A>0$.
Concavity forces every majorant above the chord between contacts.
\hfill$\square$

\paragraph{Remark (scope of the bound).}
For $\dot V=A(V)-y$, integrating the inequality with storage
$G_B(V)-(\eta/2)\log V$ bounds average surplus by $L_B$ at the
average variance up to a vanishing boundary term for bounded storage.
For this deterministic statement no concave storage function is
needed, and it holds for every cap and all parameters with the bound
$\operatorname{conc}_V\mathsf H_B$ at the average variance
(Corollary~\ref{fr2:C:det}).
For a stochastic posterior the corresponding entropy storage
$G_B(V)-\eta h$, with $h$ the posterior differential entropy, requires
a generator inequality and boundary control. The scalar bound alone
does not establish these hypotheses for arbitrary filters.

The benchmark starts strictly above $\sqrt{22.5}$. The affine
interpolant loses its decreasing slope when
$\gamma(w_B,B)=g_0$, at $B\simeq9.0164302059$.
Replacing $\eta$ at contact by $\eta'\ge0$ requires
$\eta'\le2w_B(g_0-q_i(w_B))$ for a nonincreasing marginal.
The zero of this upper bound lies in
$[26.8698859342,26.869885934201]$. The second obstruction concerns the specified storage family, in which
the marginal equals $g_0$ to the left of $r$. The first does not: at
the two contacts the multiplier is forced, so every concave
differentiable storage function with entropy coefficient $\sigma_z^2/B$
requires $\gamma(w_B,B)\le g_0$ (Proposition~\ref{fr2:P:rigid}).
Theorem~\ref{fr2:T:sharp} proves analytically, for all
$\theta=4ak/\Sigma\in[0,1)$ and $\beta=2kB/(\sigma_z\sqrt\Sigma)>\sqrt{1-\theta}$,
that $\gamma(w_B,B)-g_0$ changes sign once at a closed-form threshold
$\beta^\dagger(\theta)$ and that an increasing concave $C^1$ storage
certificate with entropy coefficient $\sigma_z^2/B$ exists if and only
if $\beta\le\beta^\dagger(\theta)$ (at the benchmark $\theta=1/10$, up
to $B^\dagger=5\beta^\dagger(1/10)=9.0164302059\ldots$;
Remark~\ref{fr2:N:bdagger}), superseding the restriction of the
interval proof above to $\theta=1/10$ and $B\le9$. A larger entropy
coefficient removes the obstruction on every interval bounded away from
$V_0$ (Proposition~\ref{fr2:P:free}); the tail is open.

\paragraph{Remark (formal scope).}
The Lean-verified algebra in \texttt{LawIVCapCore} includes the
finite-sum cost inequalities, the scalar profit bound, equilibrium
root comparisons, the monopoly cubic and the collapse threshold.
The continuous-time filtering and strategic arguments are analytic
proofs (see also the module \texttt{LawIVGameLink},
Section~\ref{lean:sec:standalone}). The continuum bound combines
analytic estimates with 50-digit interval arithmetic outside the Lean
proof. Its generator is distributed with this edition
(\texttt{verification/\allowbreak generators/\allowbreak
sec4\_4\_continuum/}) and was rerun from the distributed copy: $150{,}804$
cells, none undecided. The subdivision is deterministic and is
regenerated by the program; the cells are not stored one by one.

\section{Comparison with \c{C}etin (2025)}
\label{sec-cap-cetin}

\paragraph{Definition (finite-horizon penalty).}
In \citet{cetin2025},
one insider knows a static value $U$. On $[0,1]$ the market observes
$dY_t=\alpha_t\,dt+\sigma\,dW_t$, prices at
$S_t=E[U\mid\mathcal F_t^Y]$, and the insider pays
$(c/2)\int_0^1\alpha_t^2\,dt$ with exogenous $c>0$.
Here $c$ is a penalty coefficient, distinct from the revenue function
$c(V)$. Theorems 4.1 and 5.1 characterize equilibrium through
entropic transport potentials. With $\phi^*$ the equilibrium potential
on terminal flow, Corollary 5.1 gives
\[
 \delta=E[\operatorname{Var}(U\mid\mathcal F_1^{Y^*})]
 =c\sigma^2 E[(\phi^*)''(Y_1^*)],\qquad
 E[\text{noise-trader loss}]=\delta/c .
\]

\paragraph{Proposition (cost equivalence and distinct limits).}
Fixing $T=1/c$ and setting $k=f=0$ identifies the execution
functional with the finite-horizon penalty. For $k>0$, optimizing
one capacity over the horizon and optimizing capacity separately at
each instant give, respectively,
\[
 \inf_{T>0}\left\{\frac{\langle x^2\rangle_H}{2T}+kT\right\}
 =\sqrt{2k\langle x^2\rangle_H},\qquad
 \left\langle\inf_{T>0}\left\{\frac{x^2}{2T}+kT\right\}\right\rangle_H
 =\sqrt{2k}\langle |x|\rangle_H .
\]
The two costs coincide precisely when $|x|$ is constant almost
everywhere under normalized time and probability.

\paragraph{Proof.}
Substitution gives the first identification. Minimizing $s/(2T)+kT$
for $s\ge0$ gives $\sqrt{2ks}$, with the zero case obtained as
$T\downarrow0$. Apply this identity to $\langle x^2\rangle_H$ and
to $x^2$. The equality criterion follows from Cauchy--Schwarz.
\hfill$\square$

\paragraph{Remark (quadratic and cubic equations).}
For Gaussian $U$ of variance $\gamma_U^2$, put
$\kappa=c\sigma/\gamma_U$. In \citet[Theorem~5.2 and Corollaries~5.2--5.4]{cetin2025} the price coefficient $\lambda_C$ satisfies
\[
 \sigma^2\lambda_C^2+c\sigma^2\lambda_C=\gamma_U^2,\qquad
 \Lambda=\frac{\sigma\lambda_C}{\gamma_U}
 =\frac{\sqrt{\kappa^2+4}-\kappa}{2},\qquad
 \delta=\kappa\Lambda\gamma_U^2 .
\]
Thus $\delta$ tends to zero as $c\downarrow0$ and to $\gamma_U^2$
as $c\to\infty$. Law IV holds $k>0$ fixed as $N$ increases.
Its stationary variance tends to $2k$, and the monopoly condition
$V_1^3=2kV_0^2$ determines the aggregate charge that entry can cover.
The terminal equilibrium identity and the average solvency inequality
therefore quantify different experiments.

\citet[Theorem~6.1]{cetin2025} chooses a penalty under a revenue constraint.
The slope mandate instead constrains the response to the pricing error.
Remark 4 there distinguishes superlinear costs from the linear growth obtained
by instantaneous rental. Remark 2 there gives the binary example in which
a block trade reveals the value against continuous noise. Indeed,
$\Delta Y=\Delta X$ for a jump of informed holdings $X$ against
Brownian orders, so an injective jump reveals its argument. Such a jump
lies outside the absolutely continuous rates in the order-flow theorem.

% ======================================================================
% 06_verification_timing.tex
% The timing of verification: public charge identity, outer rigidity,
% the invisible splice, the terminal-audit law, the single-bond minimax
% problem, and the interval certificates attached to them.
% Requires only: amsmath, amssymb, amsthm (proof), booktabs.
% ======================================================================
\ifdefined\chapter
\chapter{The timing of verification}\label{sec:timing}
\providecommand{\VTsection}{\section}
\else
\section{The timing of verification}
\providecommand{\VTsection}{\subsection}
\fi
\begingroup\emergencystretch=3em
\providecommand{\VTCell}{\raggedright\hspace{0pt}}

A sanction can only be conditioned on what the verifier sees. Public
order flow is one record; a later noisy observation of the fundamental
(a \emph{mark}) is another. This chapter asks how much of an informed
trader's rent each record can remove, and how the answer depends on
when the mark is taken. The answer has three parts. A charge computed
from order flow alone removes nothing in the long run, because some
profitable strategies generate order flow with exactly the law of the
recommended one. A mark taken at a known date removes nothing either,
because the trader can return to the recommended behaviour shortly
before that date and the evidence in the mark decays exponentially in
the length of the return. What remains is a problem about marks taken
at a date the trader does not know, and for a single bounded sanction
this chapter brackets its value at a benchmark calibration.
Appendix~\ref{app:secret_audit} proves the minimax equality behind the
bracket, the existence of the long-horizon limit, and analytic bounds
valid for all parameters. Appendix~\ref{app:supplement} proves the
first-order value of a secret-date mark when the flow and mark accounts
are kept separate.

\VTsection{Setting}\label{sec:timing:setting}

\paragraph{Definition 5.1 (market).}
Fix $a,\Sigma,\sigma,T,k,\tau>0$, $f\ge0$ and a horizon $H>0$; here
$\sigma=\sigma_z$ is the volatility of noise trading. On a filtered
probability space carrying independent standard Brownian motions
$W^\mu,W^z$, an independent $\mu_0\sim N(0,v_0)$ with $v_0>0$, and an
independent $\zeta\sim N(0,1)$,
\[
 d\mu_t=-a\mu_t\,dt+\sqrt{\Sigma}\,dW^\mu_t,\qquad
 dQ_t=x_t\,dt+\sigma\,dW^z_t,\qquad Q_0=0 .
\]
A strategy $x$ is \emph{admissible} if it is progressively measurable
with respect to the filtration generated by $(\mu_0,W^\mu,W^z)$ and an
independent randomisation, and $\mathbb E\int_0^Hx_t^2\,dt<\infty$.
The variable $\zeta$ is independent of every admissible strategy.
Write $\mathcal F^Q$ for the filtration generated by $Q$, completed
and made right-continuous; the same augmentation is understood for the
filtration of any other observation process. An $\mathcal F^Q$-adapted
process $p$ with $\mathbb E\int_0^Hp_t^2\,dt<\infty$ is taken to be
jointly measurable and is identified with a progressively measurable
modification, so that its integrals against $Q$ and $W^z$ are defined. For
$u\in(0,\Sigma/(2a))$ put
\[
 A(u)=\Sigma-2au,\qquad l_u=\frac{\sqrt{A(u)}}{\sigma},\qquad
 b_u=\frac{\sigma^2l_u}{u},\qquad
 J(u)=\sigma^2l_u-\frac{\sigma^4l_u^2}{2Tu}-kT .
\]
Thus $J(u)=\sigma\sqrt{A(u)}-\sigma^2A(u)/(2Tu)-kT$ is the stationary
profit rate of Chapter~\ref{sec:cap} at capacity $T$ and error
variance $u$.

\paragraph{Definition 5.2 (posted price, payoff, recommended strategy).}
A \emph{gain schedule} is a measurable $l:[0,H]\to[0,L]$. It defines
the posted price $p$ and the variance path $V$ by
\[
 dp_t=-ap_t\,dt+l_t\,dQ_t,\quad p_0=0;\qquad
 \dot V_t=A(V_t)-\sigma^2l_t^2,\quad V_0=v_0 .
\]
The payoff of an admissible $x$ is
\[
 \Pi(x;l)=\mathbb E\int_0^H\Bigl[x_t(\mu_t-p_t)-\frac{x_t^2}{2T}-kT
 \Bigr]dt .
\]
When $V_t>0$ on $[0,H]$, the \emph{recommended strategy} is
$x^0_t=\sigma^2l_tV_t^{-1}(\mu_t-p_t)$.

\paragraph{Lemma 5.3 (shape of $J$).}
$J$ is differentiable on $(0,\Sigma/(2a))$ with
\[
 J'(u)=-\frac{a}{l_u}+\frac{\sigma^2\Sigma}{2Tu^2},
\]
and $J'$ is strictly decreasing from $+\infty$ to $-\infty$. Hence $J$
has a unique maximiser $w$, $J'>0$ on $(0,w)$, and
\begin{equation}\label{eq:vt:foc}
 b_w+\frac{l_wb_w^2}{2a}=T .
\end{equation}

\begin{proof}
Since $A'=-2a$,
\begin{gather*}
 \frac{d}{du}\,\sigma\sqrt{A(u)}=-\frac{a\sigma}{\sqrt{A(u)}}
 =-\frac{a}{l_u},\\
 \frac{d}{du}\Bigl[-\frac{\sigma^2A(u)}{2Tu}\Bigr]
 =\frac{\sigma^2(A(u)+2au)}{2Tu^2}=\frac{\sigma^2\Sigma}{2Tu^2}.
\end{gather*}
Both $-a/l_u$ and $u^{-2}$ are strictly decreasing in $u$, because
$l_u$ is strictly decreasing. As $u\downarrow0$ the second term tends
to $+\infty$ and the first stays bounded; as $u\uparrow\Sigma/(2a)$,
$l_u\downarrow0$ and the first term tends to $-\infty$ while the second
stays bounded. So $J'$ has exactly one zero $w$, positive values before
it and negative values after it. At $u=w$, using
$\Sigma=\sigma^2l_w^2+2aw$ and $\sigma^2/w=b_w/l_w$,
\[
 \frac{a}{l_w}=\frac{\sigma^4l_w^2}{2Tw^2}+\frac{a\sigma^2}{Tw}
 =\frac{b_w^2}{2T}+\frac{ab_w}{l_wT}.
\]
Multiplying by $Tl_w/a$ gives \eqref{eq:vt:foc}.
\end{proof}

\paragraph{Assumption 5.4 (standing).}
The numbers $\underline v,v_0,v,L$ satisfy
$0<\underline v<v_0<v<w$, $b_v<T$, $J(v)>f$ and $L\ge l_{v_0}$. Since
$l_u$ is strictly decreasing, $L\ge l_{v_0}>l_v>l_w$.

\paragraph{Definition 5.5 (mechanisms with a terminal mark and the
rent).}
The terminal mark is $Y_H=\mu_H+\tau\zeta$. For $C,z\ge0$ a mechanism
$(l,F_{\mathrm{flow}},F_{\mathrm{mark}})$ belongs to
$\mathcal M_H(v,C,z)$ if
\begin{enumerate}
\item $l$ is a gain schedule with $\underline v\le V_t\le v$ on
 $[0,H]$;
\item $F_{\mathrm{flow}}$ is a measurable function of the path
 $Q_{[0,H]}$ with $0\le F_{\mathrm{flow}}\le HC$, and
 $F_{\mathrm{mark}}$ is a measurable function of $(Q_{[0,H]},Y_H)$
 with $0\le F_{\mathrm{mark}}\le Hz$;
\item with $F=F_{\mathrm{flow}}+F_{\mathrm{mark}}$, the participation
 constraint $\Pi(x^0;l)-\mathbb E_0F\ge fH$ holds.
\end{enumerate}
Here $\mathbb E_x$ denotes expectation when order flow is generated by
$x$, and $\mathbb E_0=\mathbb E_{x^0}$. The \emph{rent} left by the
best mechanism is
\[
 R_H(v,C,z)=\inf_{\mathcal M_H(v,C,z)}\frac1H\Bigl[
 \sup_{x\ \mathrm{admissible}}\bigl(\Pi(x;l)-\mathbb E_xF\bigr)
 -\bigl(\Pi(x^0;l)-\mathbb E_0F\bigr)\Bigr],
\]
and the unconstrained gain from deviating is $G(v)=J(w)-J(v)>0$.
The sum $F_{\mathrm{flow}}+F_{\mathrm{mark}}$ is an equality: the flow
account may not be spent on the mark.

\VTsection{The public charge identity}\label{sec:timing:charge}

Let $m$ be the reference filter with the gain of the maximiser,
\[
 dm_t=-am_t\,dt+l_w\,dQ_t,\quad m_0=0,\qquad y_t=\mu_t-m_t,\qquad
 h=\frac{b_w^2}{4aT}.
\]

\paragraph{Theorem 5.6 (public charge identity).}
Let $p$ be any $\mathcal F^Q$-adapted process with
$\mathbb E\int_0^Hp_t^2\,dt<\infty$, progressively measurable by the
convention of Definition~5.1, and let $x$ be admissible. Then
almost surely
\begin{multline}\label{eq:vt:charge}
 \int_0^H\Bigl[x_t(\mu_t-p_t)-\frac{x_t^2}{2T}-kT\Bigr]dt
 =HJ(w)+h\bigl(y_0^2-y_H^2\bigr)
 -\frac1{2T}\int_0^H(x_t-b_wy_t)^2\,dt\\
 +\int_0^H(m_t-p_t)\,dQ_t+M_H,
\end{multline}
where
$M_H=2h\int_0^Hy_t\bigl(\sqrt\Sigma\,dW^\mu_t-l_w\sigma\,dW^z_t\bigr)
-\sigma\int_0^H(m_t-p_t)\,dW^z_t$ has mean zero. Consequently
\begin{equation}\label{eq:vt:chargeE}
 \mathbb E\int_0^H\Bigl[x_t(\mu_t-p_t)-\frac{x_t^2}{2T}-kT\Bigr]dt
 \le HJ(w)+hv_0+\mathbb E\int_0^H(m_t-p_t)\,dQ_t .
\end{equation}

\begin{proof}
\emph{Coefficients.} By definition $2ah=b_w^2/(2T)$. By
\eqref{eq:vt:foc}, $1-2hl_w=(T-l_wb_w^2/(2a))/T=b_w/T$. Since
$\Sigma=\sigma^2l_w^2+2aw$ and $\sigma^2l_w^2=b_wl_ww$,
\begin{align*}
 h(\Sigma+\sigma^2l_w^2)
 &=\frac{b_w^2}{4aT}\bigl(2b_wl_ww+2aw\bigr)
 =\frac{b_ww}{T}\cdot\frac{l_wb_w^2}{2a}+\frac{b_w^2w}{2T}\\
 &=\frac{b_ww}{T}(T-b_w)+\frac{b_w^2w}{2T}
 =b_ww-\frac{b_w^2w}{2T},
\end{align*}
and $b_ww=\sigma^2l_w$, $b_w^2w/(2T)=\sigma^4l_w^2/(2Tw)$, so
$h(\Sigma+\sigma^2l_w^2)-kT=J(w)$.

\emph{Dynamics.} From the definitions,
$dy_t=(-ay_t-l_wx_t)\,dt+\sqrt\Sigma\,dW^\mu_t-l_w\sigma\,dW^z_t$ and
$d\langle y\rangle_t=(\Sigma+\sigma^2l_w^2)\,dt$. It\^o's formula gives
\begin{align*}
 h\bigl(y_H^2-y_0^2\bigr)&=\int_0^H\bigl[-2ahy_t^2-2hl_wx_ty_t
 +h(\Sigma+\sigma^2l_w^2)\bigr]dt\\
 &\quad+2h\int_0^Hy_t\bigl(\sqrt\Sigma\,dW^\mu_t
 -l_w\sigma\,dW^z_t\bigr).
\end{align*}
Since $dQ_t=x_t\,dt+\sigma\,dW^z_t$,
$x_t(\mu_t-p_t)\,dt=x_ty_t\,dt+(m_t-p_t)\,dQ_t
-\sigma(m_t-p_t)\,dW^z_t$.

\emph{Completion of the square.} Adding the It\^o identity to the
payoff integral and using the three coefficient identities, the $dt$
integrand becomes
\[
 -\frac{x_t^2}{2T}+(1-2hl_w)x_ty_t-2ahy_t^2+h(\Sigma+\sigma^2l_w^2)-kT
 =-\frac1{2T}(x_t-b_wy_t)^2+J(w),
\]
which is \eqref{eq:vt:charge}.

\emph{Integrability.} The pair $(y,m)$ solves a linear system with
constant coefficients forced by $x$ and the two Brownian motions.
Variation of constants and the Cauchy--Schwarz inequality give
$\sup_{t\le H}\mathbb E[y_t^2+m_t^2]<\infty$ because
$\mathbb E\int_0^Hx_t^2\,dt<\infty$ and $\mathbb E\mu_0^2=v_0<\infty$.
With $\mathbb E\int_0^Hp_t^2\,dt<\infty$, both stochastic integrals in
$M_H$ have square-integrable integrands, so $\mathbb EM_H=0$, and
$\int_0^H(m_t-p_t)\,dQ_t$ is integrable. Taking expectations in
\eqref{eq:vt:charge}, dropping the nonpositive square and $-hy_H^2$,
and using $\mathbb Ey_0^2=\mathbb E\mu_0^2=v_0$ gives
\eqref{eq:vt:chargeE}.
\end{proof}

\paragraph{Proposition 5.7 (constant gain: the flow charge).}
Let Assumption~5.4 hold, so that $l_v>l_w$. Let $l_t\equiv l_v$ and
$dU_t=-aU_t\,dt+dQ_t$, $U_0=0$. Then
$p=l_vU$, $m=l_wU$, and for every admissible $x$, almost surely,
\begin{equation}\label{eq:vt:BH}
 B_H:=\int_0^H(m_t-p_t)\,dQ_t=(l_v-l_w)\Bigl[\frac{\sigma^2H}{2}
 -\frac{U_H^2}{2}-a\int_0^HU_t^2\,dt\Bigr].
\end{equation}
Hence (i) $B_H^+\le C_{\mathrm{flow}}(v)H$ on every path, with
$C_{\mathrm{flow}}(v)=\sigma^2(l_v-l_w)/2$; (ii) for every admissible
$x$, $\Pi(x;l_v)-\mathbb E_xB_H^+\le HJ(w)+hv_0$; (iii) if $Q/\sigma$
is a Brownian motion in a filtration to which $U$ is adapted, then
$\mathbb EB_H=0$ and
$\mathbb EB_H^+\le\tfrac12(l_v-l_w)\sigma^2\sqrt{H/(2a)}$.

\begin{proof}
Linearity gives $p=l_vU$ and $m=l_wU$, so $m-p=-(l_v-l_w)U$. For every
admissible $x$, $d\langle Q\rangle_t=\sigma^2dt$, and It\^o's formula
for $U_t^2/2$ gives
$\tfrac12U_H^2=-a\int_0^HU_t^2dt+\int_0^HU_t\,dQ_t+\tfrac12\sigma^2H$.
Solving for $\int_0^HU_t\,dQ_t$ and multiplying by $-(l_v-l_w)$ gives
\eqref{eq:vt:BH}. Since $l_v>l_w$ and the two subtracted terms are
nonnegative, (i) follows. For (ii), $B_H^+\ge B_H$ and
\eqref{eq:vt:chargeE} with $p=l_vU$; the hypothesis
$\mathbb E\int_0^Hp_t^2dt<\infty$ holds because $U$ solves a linear
equation forced by $x$ and $W^z$. For (iii),
$B_H=-(l_v-l_w)\int_0^HU_t\,dQ_t$ is a stochastic integral against
$\sigma$ times a Brownian motion and $U$ is an Ornstein--Uhlenbeck
process with $\mathbb EU_t^2=\sigma^2(1-e^{-2at})/(2a)\le
\sigma^2/(2a)$. Thus $\mathbb EB_H=0$ and, by the It\^o isometry,
$\mathbb EB_H^2\le(l_v-l_w)^2\sigma^4H/(2a)$. Finally
$B_H^+=(|B_H|+B_H)/2$, so
$\mathbb EB_H^+=\tfrac12\mathbb E|B_H|\le\tfrac12
(\mathbb EB_H^2)^{1/2}$.
\end{proof}

\VTsection{Outer rigidity of the recommended payoff}
\label{sec:timing:rigidity}

\paragraph{Lemma 5.8 (invisible filters).}
Let $\tilde l:[0,H]\to[0,L]$ be measurable and let $\tilde W$ solve
$\dot{\tilde W}_t=A(\tilde W_t)-\sigma^2\tilde l_t^2$,
$\tilde W_0=v_0$, with $\inf_{t\le H}\tilde W_t>0$. Let
$d\tilde m_t=-a\tilde m_t\,dt+\tilde l_t\,dQ_t$, $\tilde m_0=0$, and
$x_t=\alpha_t(\mu_t-\tilde m_t)$ with
$\alpha_t=\sigma^2\tilde l_t/\tilde W_t$. Then $x$ is admissible and:
\begin{enumerate}
\item $\tilde m_t=\mathbb E[\mu_t\mid\mathcal F^Q_t]$ and
 $\tilde W_t=\operatorname{Var}(\mu_t\mid\mathcal F^Q_t)$ for all
 $t\le H$, and the conditional law of $\mu_t$ given $\mathcal F^Q_t$
 is Gaussian;
\item $Q/\sigma$ is an $\mathcal F^Q$-Brownian motion on $[0,H]$;
\item for every $\mathcal F^Q$-adapted $p$ with
 $\mathbb E\int_0^Hp_t^2dt<\infty$ and almost every $t$,
 \[
 \mathbb E\bigl[x_t(\mu_t-p_t)\bigr]=\sigma^2\tilde l_t,\qquad
 \mathbb E\frac{x_t^2}{2T}=\frac{\sigma^4\tilde l_t^2}{2T\tilde W_t}.
 \]
\end{enumerate}
In particular, for a gain schedule $l$ with $V>0$ the recommended
strategy $x^0$ is admissible, the posted price equals
$\mathbb E_0[\mu_t\mid\mathcal F^Q_t]$, and
$\Pi(x^0;l)=\int_0^H\pi^0_t\,dt$ with
$\pi^0_t=\sigma^2l_t-\sigma^4l_t^2/(2TV_t)-kT$.
Part (2) is the inconspicuous-trading property of \citet{kyle1985} and
\citet{back1992}, in the form of the order-flow stealth theorem of
Chapter~\ref{sec:cap}; it is restated here for a filter gain $\tilde l$
that need not be the posted one.

\begin{proof}
The coefficient $\alpha$ is bounded and measurable, so
$(\mu,\tilde m,Q)$ is the unique strong solution of a linear system
and is jointly Gaussian with bounded second moments; $x$ is
admissible. Put $\tilde Q_t=Q_t+\int_0^t\alpha_s\tilde m_s\,ds$, so
that $d\tilde Q_t=\alpha_t\mu_t\,dt+\sigma\,dW^z_t$. The process
$\tilde m_t=\int_0^te^{-a(t-s)}\tilde l_s\,dQ_s$ is
$\mathcal F^Q$-adapted, hence so is $\tilde Q$. Conversely
$d\tilde m_t=-(a+\tilde l_t\alpha_t)\tilde m_t\,dt
+\tilde l_t\,d\tilde Q_t$ shows that $\tilde m$, and therefore
$Q=\tilde Q-\int\alpha\tilde m$, is adapted to the filtration of
$\tilde Q$. The two filtrations coincide; here and in (2) the
filtrations are the completed right-continuous ones of
Definition~5.1, for which the Kalman--Bucy theorem and the Brownian
property of the innovation are stated. The pair $(\mu,\tilde Q)$ is
a linear Gaussian signal and observation with bounded deterministic
coefficients, so the Kalman--Bucy theorem (\citealp[Chapter~10]{liptsershiryaev2001}) applies: the conditional law is Gaussian with mean
$\hat\mu$ and deterministic variance $\hat W$ solving
\[
 d\hat\mu_t=-a\hat\mu_t\,dt+\frac{\hat W_t\alpha_t}{\sigma^2}
 \bigl(d\tilde Q_t-\alpha_t\hat\mu_t\,dt\bigr),\qquad
 \dot{\hat W}_t=\Sigma-2a\hat W_t-\frac{\alpha_t^2\hat W_t^2}{\sigma^2},
\]
with $\hat\mu_0=0$, $\hat W_0=v_0$, and the innovation
$\sigma^{-1}(\tilde Q_t-\int_0^t\alpha_s\hat\mu_s\,ds)$ is a Brownian
motion in the observation filtration. Since
$\alpha_t^2\tilde W_t^2/\sigma^2=\sigma^2\tilde l_t^2$, the function
$\tilde W$ solves the same Riccati equation as $\hat W$. Its
right-hand side is locally Lipschitz in the state, uniformly in $t$,
so $\hat W=\tilde W$. Then $\hat W_t\alpha_t/\sigma^2=\tilde l_t$ and
\[
 d(\hat\mu_t-\tilde m_t)=-(a+\tilde l_t\alpha_t)
 (\hat\mu_t-\tilde m_t)\,dt,\qquad\hat\mu_0-\tilde m_0=0,
\]
so $\hat\mu=\tilde m$. This is (1). The innovation is
$\sigma^{-1}(Q_t-\int_0^t\alpha_s(\hat\mu_s-\tilde m_s)ds)
=\sigma^{-1}Q_t$, which is (2). For (3),
$\mathbb E[x_t\mid\mathcal F^Q_t]=0$ by (1), and
$(\tilde m_t-p_t)x_t$ is integrable, so
$\mathbb E[x_t(\mu_t-p_t)]=\mathbb E[x_t(\mu_t-\tilde m_t)]
=\alpha_t\tilde W_t=\sigma^2\tilde l_t$ and
$\mathbb Ex_t^2=\alpha_t^2\tilde W_t=\sigma^4\tilde l_t^2/\tilde W_t$.
The last statement is the case $\tilde l=l$, $\tilde W=V$,
$\tilde m=p$.
\end{proof}

\paragraph{Theorem 5.9 (deficit identity and coercivity).}
Let $l$ be a gain schedule with $\underline v\le V_t\le v$. For almost
every $t\in[0,H]$,
\begin{multline}\label{eq:vt:deficit}
 J(v)-\pi^0_t=J'(v)(v-V_t)
 +\frac{\sigma^2(1-b_v/T)}{2l_v}(l_t-l_v)^2
 +\frac{1-b_v/T}{2l_v}\dot V_t\\
 +\frac{\sigma^4}{2TV_t}\Bigl(l_t-\frac{l_vV_t}{v}\Bigr)^2 .
\end{multline}
Consequently, with
$c(v)=\min\{J'(v),\sigma^2(1-b_v/T)/(2l_v)\}>0$ and
$K_0(v)=(1-b_v/T)(v_0-\underline v)/(2l_v)$,
\begin{equation}\label{eq:vt:coercive}
 HJ(v)-\Pi(x^0;l)\ge c(v)\int_0^H\bigl[(v-V_t)+(l_t-l_v)^2\bigr]dt
 -K_0(v)\ge-K_0(v).
\end{equation}

\begin{proof}
Expanding the square,
\[
 \frac1{V_t}\Bigl(l_t-\frac{l_vV_t}{v}\Bigr)^2
 =\Bigl(\frac{l_t^2}{V_t}-\frac{l_v^2}{v}\Bigr)
 -\frac{2l_v}{v}(l_t-l_v)+\frac{l_v^2}{v^2}(V_t-v).
\]
Multiplying by $\sigma^4/(2T)$ and using $b_v=\sigma^2l_v/v$,
\[
 \frac{\sigma^4l_t^2}{2TV_t}-\frac{\sigma^4l_v^2}{2Tv}
 =\frac{\sigma^2b_v}{T}(l_t-l_v)-\frac{b_v^2}{2T}(V_t-v)
 +\frac{\sigma^4}{2TV_t}\Bigl(l_t-\frac{l_vV_t}{v}\Bigr)^2 .
\]
Since $J(v)-\pi^0_t=-\sigma^2(l_t-l_v)
+\sigma^4l_t^2/(2TV_t)-\sigma^4l_v^2/(2Tv)$, this gives
\[
 J(v)-\pi^0_t=-\sigma^2\Bigl(1-\frac{b_v}{T}\Bigr)(l_t-l_v)
 +\frac{b_v^2}{2T}(v-V_t)
 +\frac{\sigma^4}{2TV_t}\Bigl(l_t-\frac{l_vV_t}{v}\Bigr)^2 .
\]
Subtracting $0=\Sigma-2av-\sigma^2l_v^2$ from the Riccati equation,
$\dot V_t=2a(v-V_t)-\sigma^2[2l_v(l_t-l_v)+(l_t-l_v)^2]$ for almost
every $t$, that is,
\[
 l_t-l_v=\frac{2a(v-V_t)-\dot V_t}{2\sigma^2l_v}
 -\frac{(l_t-l_v)^2}{2l_v}.
\]
Substituting, the coefficient of $(v-V_t)$ is
\[
 \frac{b_v^2}{2T}+\frac{ab_v}{l_vT}-\frac{a}{l_v}
 =\frac{\sigma^2(\sigma^2l_v^2+2av)}{2Tv^2}-\frac{a}{l_v}
 =\frac{\sigma^2\Sigma}{2Tv^2}-\frac{a}{l_v}=J'(v),
\]
which proves \eqref{eq:vt:deficit}. Now integrate over $[0,H]$ and use
Lemma~5.8 for $\Pi(x^0;l)=\int_0^H\pi^0_tdt$. The function $V$ is
absolutely continuous, so
$\int_0^H\dot V_tdt=V_H-v_0\ge\underline v-v_0$; since $b_v<T$ the
third term integrates to at least $-K_0(v)$. The last term is
nonnegative. By Lemma~5.3, $J'(v)>0$, and $v-V_t\ge0$. This gives
\eqref{eq:vt:coercive}.
\end{proof}

\paragraph{Corollary 5.10 (constant gain).}
For $l\equiv l_v$, $V_t=v+(v_0-v)e^{-2at}\in[v_0,v)$ and
\[
 HJ(v)-\Pi(x^0;l_v)=\frac{\sigma^4l_v^2}{4aTv}\log\frac{V_H}{v_0}
 \le K_v:=\frac{\sigma^4l_v^2}{4aTv}\log\frac{v}{v_0}.
\]

\begin{proof}
The Riccati equation reads $\dot V_t=2a(v-V_t)$, which gives $V_t$.
By Lemma~5.8,
$J(v)-\pi^0_t=\frac{\sigma^4l_v^2}{2T}(V_t^{-1}-v^{-1})
=\frac{\sigma^4l_v^2}{2Tv}\cdot\frac{v-V_t}{V_t}
=\frac{\sigma^4l_v^2}{4aTv}\cdot\frac{d}{dt}\log V_t$.
Integrate over $[0,H]$ and use $V_H<v$.
\end{proof}

\VTsection{Terminal marks: the splice and the limit law}
\label{sec:timing:terminal}

\paragraph{Definition 5.11 (the splice).}
Fix a gain schedule $l$ with $\underline v\le V_t\le v$ and $D\in(0,H)$.
Put $t_s=H-D$, $\tilde l_t=l_w$ for $t\le t_s$ and $\tilde l_t=l_t$
for $t>t_s$. Let $W$ and $m^s$ be the variance and filter of
Lemma~5.8 for $\tilde l$, and
$x^s_t=\sigma^2\tilde l_tW_t^{-1}(\mu_t-m^s_t)$. The trader earns at
the maximiser's rate until $t_s$ and adopts the posted gain for the
last $D$ units of time, without resetting the private filter.

\paragraph{Lemma 5.12 (properties of the splice).}
Let $t_0(v)=\frac1{2a}\log\frac{w-v_0}{w-v}$ and assume $H-D\ge t_0(v)$.
Then:
\begin{enumerate}
\item $W_t=w+(v_0-w)e^{-2at}\in[v_0,w)$ on $[0,t_s]$, and on $[t_s,H]$
 \[
 W_t-V_t=(W_{t_s}-V_{t_s})e^{-2a(t-t_s)},\qquad
 0\le W_t-V_t\le(w-\underline v)e^{-2a(t-t_s)} .
 \]
 In particular $W_t\ge\min\{v_0,\underline v\}=\underline v>0$ on
 $[0,H]$, so Lemma~5.8 applies to $x^s$.
\item Under $x^s$, $Q/\sigma$ is an $\mathcal F^Q$-Brownian motion on
 $[0,H]$; the law of $Q_{[0,H]}$ is the same under $x^s$ and $x^0$.
\item $m^s_t-p_t=(m^s_{t_s}-p_{t_s})e^{-a(t-t_s)}$ on $[t_s,H]$ and
 $\mathbb E_s(m^s_H-p_H)^2\le\sigma^2L^2e^{-2aD}/(2a)$.
\item $\Pi(x^s;l)\ge(H-D)J(w)-K_w-DC_{\mathrm{loss}}$, where
 \[
 K_w=\frac{\sigma^4l_w^2}{4aTw}\log\frac{w}{v_0},\qquad
 C_{\mathrm{loss}}=\frac{\sigma^4L^2}{2T\underline v}+kT .
 \]
\end{enumerate}

\begin{proof}
(1) On $[0,t_s]$, $\sigma^2l_w^2=\Sigma-2aw$ gives
$\dot W_t=2a(w-W_t)$ and the stated solution. On $(t_s,H]$ both $W$
and $V$ solve $\dot u=\Sigma-2au-\sigma^2l_t^2$, so
$\frac{d}{dt}(W_t-V_t)=-2a(W_t-V_t)$. At $t_s$,
$W_{t_s}=w-(w-v_0)e^{-2at_s}\ge v$ because $t_s\ge t_0(v)$, while
$\underline v\le V_{t_s}\le v$ and $W_{t_s}<w$. Hence
$0\le W_{t_s}-V_{t_s}\le w-\underline v$, and $W_t\ge V_t\ge
\underline v$ on $[t_s,H]$.

(2) Lemma~5.8(2) for $\tilde l$ and for $l$: under either strategy
$Q/\sigma$ is a Brownian motion on $[0,H]$, and a continuous process
that is a Brownian motion in its own filtration has Wiener law.

(3) On $(t_s,H]$ both $m^s$ and $p$ solve $du=-au\,dt+l_t\,dQ_t$, so
their difference decays at rate $a$. On $[0,t_s]$,
$m^s_{t_s}-p_{t_s}=\int_0^{t_s}e^{-a(t_s-r)}(l_w-l_r)\,dQ_r$. By (2)
and the It\^o isometry,
$\mathbb E_s(m^s_{t_s}-p_{t_s})^2=\sigma^2\int_0^{t_s}
e^{-2a(t_s-r)}(l_w-l_r)^2dr\le\sigma^2L^2/(2a)$, because
$0\le l_r\le L$ and $0<l_w\le L$.

(4) By Lemma~5.8(3) the expected profit rate of $x^s$ against the
posted price is
$\sigma^2\tilde l_t-\sigma^4\tilde l_t^2/(2TW_t)-kT$. On $[0,t_s]$
this equals $J(w)-\frac{\sigma^4l_w^2}{2Tw}\cdot\frac{w-W_t}{W_t}
=J(w)-\frac{\sigma^4l_w^2}{4aTw}\frac{d}{dt}\log W_t$, whose integral
is $t_sJ(w)-\frac{\sigma^4l_w^2}{4aTw}\log(W_{t_s}/v_0)\ge
t_sJ(w)-K_w$. On $(t_s,H]$ the rate is at least
$-\sigma^4L^2/(2T\underline v)-kT$ since $l_t\ge0$, $l_t\le L$ and
$W_t\ge\underline v$.
\end{proof}

\paragraph{Lemma 5.13 (evidence in a terminal mark).}
Under the hypotheses of Lemma~5.12, let $P_s$ and $P_0$ be the laws of
$(Q_{[0,H]},Y_H)$ under $x^s$ and $x^0$. Then
\[
 \operatorname{TV}(P_s,P_0)\le C_{\mathrm{TV}}\,e^{-aD},\qquad
 C_{\mathrm{TV}}=\Bigl[\frac{(w-\underline v)^2}{8\tau^4}
 +\frac{\sigma^2L^2}{8a\tau^2}\Bigr]^{1/2}.
\]

\begin{proof}
By Lemma~5.8(1) and the independence of $\zeta$, conditionally on
$Q_{[0,H]}$ the mark is $N(p_H,V_H+\tau^2)$ under $x^0$ and
$N(m^s_H,W_H+\tau^2)$ under $x^s$. The two laws of $Q_{[0,H]}$
coincide by Lemma~5.12(2), so the chain rule for relative entropy and
the Gaussian formula give, with
$u=(W_H-V_H)/(V_H+\tau^2)\ge0$,
\[
 \operatorname{KL}(P_s\Vert P_0)=\frac12\,\mathbb E_s\Bigl[
 u-\log(1+u)+\frac{(m^s_H-p_H)^2}{V_H+\tau^2}\Bigr].
\]
For $u\ge0$, $u-\log(1+u)\le u^2/2$, and $V_H+\tau^2\ge\tau^2$. By
Lemma~5.12(1) and (3),
\[
 \operatorname{KL}(P_s\Vert P_0)\le
 \frac{(w-\underline v)^2}{4\tau^4}e^{-4aD}
 +\frac{\sigma^2L^2}{4a\tau^2}e^{-2aD}
 \le2C_{\mathrm{TV}}^2e^{-2aD}.
\]
Pinsker's inequality $\operatorname{TV}\le(\operatorname{KL}/2)^{1/2}$
completes the proof.
\end{proof}

\paragraph{Theorem 5.14 (terminal marks do not reduce the long-run rent).}
Let Assumption~5.4 hold and $z\ge0$.
\begin{enumerate}
\item \emph{Lower bound.} For every $C\ge0$ and every $D\in(0,H)$ with
 $H-D\ge t_0(v)$,
 \begin{equation}\label{eq:vt:lower}
 R_H(v,C,z)\ge G(v)-\frac{K_0(v)+K_w+D\,(J(w)+C_{\mathrm{loss}})}{H}
 -z\,C_{\mathrm{TV}}\,e^{-aD}.
 \end{equation}
\item \emph{Upper bound.} Let $C\ge C_{\mathrm{flow}}(v)$ and put
 $\beta_v=(l_v-l_w)\sigma^2/(2\sqrt{2a})$. For every $H$ such that
 $H(J(v)-f)\ge K_v+\beta_v\sqrt H$,
 \begin{equation}\label{eq:vt:upper}
 R_H(v,C,z)\le G(v)+\frac{hv_0+K_v}{H}+\frac{\beta_v}{\sqrt H}.
 \end{equation}
\item Consequently, for $C\ge C_{\mathrm{flow}}(v)$ and every fixed
 $z\in[0,\infty)$,
 \[
 \lim_{H\to\infty}R_H(v,C,z)=G(v).
 \]
 With $D=a^{-1}\log H$, which is admissible in (1) once $H>1$ is so
 large that $D<H$ and $H-D\ge t_0(v)$, the lower bound has error
 $O((\log H+z)/H)$. All constants are continuous in $v$, so the
 convergence is uniform on every compact interval
 $I\subset(v_0,w)$ on which $b_v<T$ and $J(v)>f$, provided
 $C\ge\max_{v\in I}C_{\mathrm{flow}}(v)$.
\end{enumerate}

\begin{proof}
(1) If $\mathcal M_H(v,C,z)$ is empty the infimum is $+\infty$. Fix a
mechanism in the class. The supremum over $x$ is at least the value at
$x^s$, so the bracket in Definition~5.5 is at least
\[
 \Pi(x^s;l)-\Pi(x^0;l)
 -\bigl(\mathbb E_sF_{\mathrm{flow}}-\mathbb E_0F_{\mathrm{flow}}\bigr)
 -\bigl(\mathbb E_sF_{\mathrm{mark}}-\mathbb E_0F_{\mathrm{mark}}\bigr).
\]
The flow term vanishes: $F_{\mathrm{flow}}$ is a function of
$Q_{[0,H]}$, whose law is the same under $x^s$ and $x^0$
(Lemma~5.12(2)). The mark term is at most
$Hz\operatorname{TV}(P_s,P_0)\le HzC_{\mathrm{TV}}e^{-aD}$, because
$0\le F_{\mathrm{mark}}\le Hz$ is a function of $(Q_{[0,H]},Y_H)$
(Lemma~5.13). By Lemma~5.12(4) and \eqref{eq:vt:coercive},
$\Pi(x^s;l)-\Pi(x^0;l)\ge(H-D)J(w)-K_w-DC_{\mathrm{loss}}
-HJ(v)-K_0(v)$. Dividing by $H$ and taking the infimum over
mechanisms gives \eqref{eq:vt:lower}.

(2) Consider $l\equiv l_v$, $F_{\mathrm{flow}}=B_H^+$,
$F_{\mathrm{mark}}=0$. The schedule is admissible: $l_v\le L$ and
$V_t\in[v_0,v)\subset[\underline v,v]$ by Corollary~5.10. By
\eqref{eq:vt:BH}, $B_H$ is a measurable function of $Q_{[0,H]}$, and
$0\le B_H^+\le C_{\mathrm{flow}}(v)H\le CH$ by Proposition~5.7(i).
Under $x^0$, $Q/\sigma$ is an $\mathcal F^Q$-Brownian motion
(Lemma~5.8) and $U$ is $\mathcal F^Q$-adapted, so
Proposition~5.7(iii) and Corollary~5.10 give
\[
 \Pi(x^0;l_v)-\mathbb E_0B_H^+\ge HJ(v)-K_v-\beta_v\sqrt H .
\]
The right-hand side is at least $fH$ by hypothesis, so the mechanism
lies in $\mathcal M_H(v,C,z)$. By Proposition~5.7(ii),
$\sup_x(\Pi(x;l_v)-\mathbb E_xB_H^+)\le HJ(w)+hv_0$. Subtracting and
dividing by $H$ gives \eqref{eq:vt:upper}.

(3) Since $J(v)>f$, the hypothesis of (2) holds for all large $H$, and
\eqref{eq:vt:upper} gives $\limsup_HR_H\le G(v)$. With
$D=a^{-1}\log H$, $e^{-aD}=1/H$ and $H-D\ge t_0(v)$ for large $H$, so
\eqref{eq:vt:lower} gives $R_H\ge G(v)-O((\log H+z)/H)$. The constants
$K_0,K_v,K_w,C_{\mathrm{loss}},C_{\mathrm{TV}},\beta_v,h,t_0$ are
continuous functions of $v$ on $I$ and the threshold on $H$ in (2) is
bounded on $I$ because $\min_I(J-f)>0$.
\end{proof}

\paragraph{Corollary 5.15 (the mark budget grows exponentially in the
lag).}
Under Assumption~5.4, suppose a mechanism in $\mathcal M_H(v,C,z)$
leaves rent at most $\varepsilon H$, meaning that the bracket in
Definition~5.5 is at most $\varepsilon H$. Then for every $D\in(0,H)$
with $H-D\ge t_0(v)$,
\[
 z\ge\frac{e^{aD}}{C_{\mathrm{TV}}}\Bigl[G(v)-\varepsilon
 -\frac{K_0(v)+K_w+D\,(J(w)+C_{\mathrm{loss}})}{H}\Bigr].
\]

\begin{proof}
The proof of Theorem~5.14(1) bounds the bracket of each mechanism in
the class from below by $H$ times the right-hand side of
\eqref{eq:vt:lower}. Rearranging gives the claim.
\end{proof}

\paragraph{Remark 5.16 (reading and scope).}
A trader who stops exploiting $D$ units of time before a known audit
date forgoes a fraction $D/H$ of the gain, while the evidence left in
the mark is of order $e^{-aD}$. A sanction that deters must therefore
have size of order $e^{aD}$ times the gain. This is a necessary
condition; no sufficient funded sanction is constructed here.
Theorem~5.14 is proved for deterministic gain schedules (see Theorem~\ref{sa:thm:adapted} for adapted step schedules), Gaussian
priors, a Gaussian mark with noise independent of every strategy, and
an additive split of the sanction. If the split is dropped and the
sanction is any measurable function $F$ of $(Q_{[0,H]},Y_H)$ with
$0\le F\le H(C+z)$, the flow budget can be spent on the mark and the
lower bound \eqref{eq:vt:lower} acquires the term
$-(C+z)\,C_{\mathrm{TV}}e^{-aD}$ in place of
$-z\,C_{\mathrm{TV}}e^{-aD}$, by the same proof; the limit in
Theorem~5.14(3) is unchanged. Two related directions lie outside the
scope of this chapter. First, for publicly observable gain schedules
$l_t$ adapted to $\mathcal F^Q$ that keep $\underline v\le V_t\le v$
almost surely, the upper bound of Theorem~5.14(2) uses only the constant
schedule $l\equiv l_v$ and the lower bound carries over, with the same constants, when the schedule is piecewise
constant in time and the bound $\underline v\le V_t\le v$ holds on
every path (Theorem~\ref{sa:thm:adapted}); for schedules that vary
continuously in time the extension requires strong solutions of a
path-dependent closed loop and is not proved (whereas the pathwise cap of Proposition~5.7(i) uses constant
$l_v$ and does not hold for arbitrary time-varying gains). Second, when the terminal mark is replaced by a mark at a secret date
$S\sim\mathrm{Unif}(0,H)$ under the strictly additive split budget
$F=F_{\mathrm{flow}}+F_{\mathrm{mark}}$ with
$C\ge\max_IC_{\mathrm{flow}}$, the conclusion of Theorem~5.14(3)
changes: the mark has a positive first-order value. With $R_H(v,z)$ the
rent of Definition~5.5 for the record $(Q_{[0,H]},S,Y_S)$,
\[
 \lim_{z\downarrow0}\ \limsup_{H\to\infty}\ \sup_{v\in I}
 \Bigl|\frac{G(v)-R_H(v,z)}{z}-M(v)\Bigr|=0 ,
\]
where $M(v)$ is the expected total variation distance between the
stationary two-sided smoother laws of the mark under $x^w$ and under
$x^0$ (Theorem~\ref{ha:thm:unif} of Appendix~\ref{app:supplement},
proved there for deterministic gain schedules under Assumption~5.4 on a
compact interval $I$; $M(0.20)=0.2557$ at the benchmark with
$\tau=0.10$). The limit in $H$ is taken first. The statement gives the
slope at $z=0$ and no bound at a fixed positive $z$. Once the
split between flow and mark accounts is dropped in favour of a single
combined bond $0\le F\le HC$ at fixed $C>0$, the principal need not
reserve $C_{\mathrm{flow}}(v)$ for order flow alone and multi-pole or
nonlinear deviations compete directly, leading to the single-bond
minimax problem of the next section.

\paragraph{Remark 5.17 (benchmark values).}
At the benchmark calibration $a=0.3$, $\Sigma=\sigma=1$, $k=0.05$,
$f=0.20$, $v_0=0.160384346142429$ (the lower root of $J=f$ at
$T=7.50667866457336$), one has $w=0.436726246587029$,
$J(w)=0.371163821582903$ and $h=0.4295242287$. On $I=[0.18,0.22]$
with $\underline v=0.10$: $\max_Ib_v/T=0.6989757303$,
$\min_IJ'=1.0541808982$, $\min_Ic(v)=0.1593635842$,
$\max_IK_0(v)=0.0141246709$, and
$\max_IC_{\mathrm{flow}}(v)=0.0427045295$. Also $G(0.18)=0.1321166796$,
$G(0.20)=0.1014869586$ and $G(0.22)=0.0776288648$. These are rounded
evaluations of the closed forms above in ordinary floating point; they
illustrate the theorem and are not interval certificates.

\VTsection{The unrestricted single-bond minimax problem}
\label{sec:timing:bond}

\paragraph{Definition 5.18 (single bond with a secret audit date).}
Fix $v$ as in Assumption~5.4 and the constant gain $l\equiv l_v$. Let
$S$ be uniform on $(0,H)$, independent of everything else and
unobserved by the trader, and let the audit record be
$\mathcal A=(Q_{[0,H]},S,Y_S)$ with $Y_S=\mu_S+\tau\zeta$. For
$C\ge0$ let $\mathcal F_H(C)$ be the set of measurable functions
$F=\varphi(\mathcal A)$ with $0\le F\le HC$. With
$g_H(x)=H^{-1}[\Pi(x;l_v)-\Pi(x^0;l_v)]$ put
\[
 R^{\mathrm{sb}}_H(v,C)=\inf_{F\in\mathcal F_H(C)}\Phi_H(F),\qquad
 \Phi_H(F)=\sup_{x\ \mathrm{admissible}}\Bigl[g_H(x)
 -\frac{\mathbb E_xF-\mathbb E_0F}{H}\Bigr],
\]
and call $\mathfrak D_H(v,C)=G(v)-R^{\mathrm{sb}}_H(v,C)$ the
\emph{deterrence gain} of a bond of size $C$ per unit time. For a
probability vector $\lambda$ on finitely many admissible strategies
$x^1,\dots,x^n$ write $P^{\mathcal A}_\lambda=\sum_i\lambda_iP^{\mathcal
A}_{x^i}$ for the mixture of the laws of the audit record.

\paragraph{Proposition 5.19 (elementary structure).}
Under Assumption~5.4:
\begin{enumerate}
\item $0\le R^{\mathrm{sb}}_H(v,C)\le\sup_xg_H(x)\le
 G(v)+C_{\mathrm{flow}}(v)+(hv_0+K_v)/H$;
\item $C\mapsto R^{\mathrm{sb}}_H(v,C)$ is nonincreasing and convex on
 $[0,\infty)$, so $\mathfrak D_H(v,\cdot)$ is nondecreasing and
 concave;
\item $\mathfrak D_H(v,0)\le(K_0(v)+K_w)/H$.
\end{enumerate}

\begin{proof}
(1) Taking $x=x^0$ in the supremum gives $\Phi_H(F)\ge0$ for every $F$,
and $F=0$ gives $R^{\mathrm{sb}}_H\le\sup_xg_H(x)$. By
\eqref{eq:vt:chargeE} and Proposition~5.7(i),
$\Pi(x;l_v)\le HJ(w)+hv_0+C_{\mathrm{flow}}(v)H$, and
$\Pi(x^0;l_v)\ge HJ(v)-K_v$ by Corollary~5.10.

(2) Monotonicity holds because $\mathcal F_H(C)\subset\mathcal
F_H(C')$ for $C\le C'$. For each admissible $x$ the map
$F\mapsto g_H(x)-(\mathbb E_xF-\mathbb E_0F)/H$ is affine, so
$\Phi_H$ is convex, and it is finite on bounded $F$ by (1). Let
$\theta\in[0,1]$, $F_i\in\mathcal F_H(C_i)$ and
$C_\theta=\theta C_1+(1-\theta)C_2$. Then
$\theta F_1+(1-\theta)F_2\in\mathcal F_H(C_\theta)$, so
$R^{\mathrm{sb}}_H(v,C_\theta)\le\theta\Phi_H(F_1)
+(1-\theta)\Phi_H(F_2)$. Taking infima over $F_1$ and $F_2$ gives
convexity.

(3) For $C=0$ the only bond is $F=0$ and
$R^{\mathrm{sb}}_H(v,0)=\sup_xg_H(x)$. Let $x^w$ be the strategy of
Lemma~5.8 with $\tilde l\equiv l_w$, for which
$\tilde W_t=w+(v_0-w)e^{-2at}\ge v_0$. The computation in the proof of
Lemma~5.12(4) with $t_s=H$ gives $\Pi(x^w;l_v)\ge HJ(w)-K_w$, and
\eqref{eq:vt:coercive} gives $\Pi(x^0;l_v)\le HJ(v)+K_0(v)$. Hence
$\sup_xg_H\ge G(v)-(K_0(v)+K_w)/H$.
\end{proof}

\paragraph{Theorem (limit, duality and the empty bond; proofs in
Appendix~\ref{app:secret_audit}).}
Under Assumption~5.4, for every $C\ge0$:
(i) $\mathfrak D_\infty(v,C)=\lim_{H\to\infty}\mathfrak D_H(v,C)$
exists, is concave, nondecreasing and $1$-Lipschitz in $C$, and does
not depend on $v_0$ (Theorem~\ref{ml:thm:limit},
Corollary~\ref{ml:cor:prop});
(ii) at every finite $H$ an optimal bond exists and the inequality
\eqref{eq:vt:weak} of Theorem~5.20 below is an equality after the
infimum over mixtures
(Theorems~\ref{sa:thm:duality} and~\ref{sa:thm:saddle});
(iii) $\mathfrak D_\infty(v,0)<0$, with $R^{\mathrm{sb}}_\infty(v,0)$ in
closed form (Theorem~\ref{ml:thm:zero}), $\mathfrak D_\infty(v,C)>0$
for $C>C_{\mathrm{flow}}(v)$ (Theorem~\ref{sa:thm:small}), and
$\mathfrak D_\infty(v,C)\to G(v)$ exponentially fast as $C\to\infty$
(Corollary~\ref{sa:cor:trunc}).
The one-sided rate of (i) holds with a constant that evaluates in
floating point to about $1.1$ at the benchmark
(Theorem~\ref{tk:thm:main}, Numerical result~\ref{tk:num:K}). No
finite-horizon value of the single-bond problem has been computed, and
Certificate~5.24 is not one, so no certificate of this chapter is
transferred to the limit by it (Remark~\ref{tk:rem:scope}).
A bond with an all-or-nothing flow account and a test of one smoothed
mark residual gives a lower bound for $\mathfrak D_\infty(v,C)$ for all
parameters (Theorem~\ref{ob:thm:main}).

\paragraph{Theorem 5.20 (shortfall plus detectability).}
For every $C\ge0$ and every finitely supported $\lambda$,
\begin{equation}\label{eq:vt:weak}
 \mathfrak D_H(v,C)\le\sum_i\lambda_i\bigl(G(v)-g_H(x^i)\bigr)
 +C\,\operatorname{TV}\bigl(P^{\mathcal A}_\lambda,P^{\mathcal A}_0\bigr).
\end{equation}
In particular, if the law of $Q_{[0,H]}$ under each $x^i$ equals its
law under $x^0$, the total variation in \eqref{eq:vt:weak} equals the
expectation over $(Q_{[0,H]},S)$ of the total variation between the
conditional laws of the mark $Y_S$.

\begin{proof}
Fix $F=\varphi(\mathcal A)\in\mathcal F_H(C)$. A supremum dominates
every average, so
\[
 \Phi_H(F)\ge\sum_i\lambda_ig_H(x^i)
 -\frac1H\int\varphi\,d\bigl(P^{\mathcal A}_\lambda-P^{\mathcal A}_0\bigr).
\]
Because $0\le\varphi\le HC$, the integral is at most
$HC\,(P^{\mathcal A}_\lambda-P^{\mathcal A}_0)^+(\Omega)
=HC\operatorname{TV}(P^{\mathcal A}_\lambda,P^{\mathcal A}_0)$. Taking
the infimum over $F$ and subtracting from $G(v)$ gives
\eqref{eq:vt:weak}. For the last statement, $S$ is independent of
$(\mu,Q)$ under every strategy, so the laws of $(Q_{[0,H]},S)$ agree
and the total variation of the joint laws is the expected total
variation of the conditional laws.
\end{proof}

\paragraph{Remark 5.21 (what the inequality does and does not give).}
Inequality \eqref{eq:vt:weak} is the weak half of a minimax relation:
every deviation, or mixture of deviations, bounds the deterrence gain
from above by its payoff shortfall relative to $G(v)$ plus $C$ times
its detectability. The reverse inequality, which would identify
$\mathfrak D_H$ with the infimum of the right-hand side over all
mixtures, is proved in Appendix~\ref{app:secret_audit}
(Theorem~\ref{sa:thm:duality}): the bonds form a weak-$*$ compact set
and the minimum over bonds is attained, while the infimum over
deviations is attained only in a closure
(Theorem~\ref{sa:thm:saddle}). Upper bounds on $\mathfrak D_H$ therefore need only a
deviation; lower bounds need an explicit bond together with a bound on
the best response to it over all admissible strategies.

\VTsection{Interval certificates at the benchmark calibration}
\label{sec:timing:cert}

The statements in this section are numerical. Each is the output of a
computation in outward-rounded interval arithmetic and is recorded with
its exact scope. They are certificates and not theorems of this
chapter: the analytic reductions that connect each computed enclosure
to the objects of Definitions~5.5 and 5.18 are implemented in the
generating programs and are not reproduced as proofs here. The
generating programs are distributed with this edition
(Table~\ref{tab:vt:shipped}); Remark~5.26 states which of them have been
rerun from the distributed copies and which rest on recorded runs.
The benchmark calibration is that of Remark~5.17 with $\tau=0.10$,
$C=0.05$ and $I=[0.18,0.22]$.

\paragraph{Certificate 5.22 (single-bond bracket).}
Combining the three-state upper enclosure below with the two-account
lower enclosure of Certificate~\ref{ob:num:bench}
(Appendix~\ref{app:secret_audit}) gives
\begin{equation}\label{eq:vt:bracket}
\begin{aligned}
 0.0073977&\le\liminf_{H\to\infty}\inf_{v\in I}
 \mathfrak D_H(v,0.05)\\
 &\le\limsup_{H\to\infty}\inf_{v\in I}
 \mathfrak D_H(v,0.05)\le0.0109828038513763 .
\end{aligned}
\end{equation}
The upper bound is an instance of Theorem~5.20 at $v=0.22$ in the
stationary limit. The deviation is linear and Gaussian with invisible
order flow: $x_t=c^\top(Z_t-\hat Z_t)$ for a three-dimensional state
$Z$ whose first coordinate is $\mu$ and whose other coordinates are
stable filters of $\mu$, with $\hat Z$ the conditional mean given
$\mathcal F^Q$. Its filtering Riccati equation is enclosed by a
Krawczyk interval Newton step, positive definiteness and stability are
verified by leading minors and the Routh--Hurwitz conditions, and the
limiting detectability is enclosed by a monotone Riemann sum with
$200{,}000$ panels at 80 decimal digits, giving the interval
$[0.0109825604327477405,\ 0.0109828038513762754]$ for the right-hand
side of \eqref{eq:vt:weak}. Within the same family, deviations with a
two-dimensional state give the weaker enclosure
$\mathfrak D\le0.0109924682367044$. An earlier explicit bond built from
a smoothed three-pole detector with a cubic correction gives the
certified lower bound $0.0048386700609468$ (ratio $2.27$). The larger
lower bound $0.0073977$ in \eqref{eq:vt:bracket} (computed lower
endpoint $0.007399624127$, ratio $1.485$) comes from the two-account
bond of Theorem~\ref{ob:thm:main}: Certificate~\ref{ob:num:bench} takes
that asymptotic theorem as given and encloses the inputs on its
right-hand side in outward-rounded interval arithmetic, using a
positive-term interval series with an explicit geometric remainder for
$\operatorname{erf}$.

\paragraph{Certificate 5.23 (a nonlinear deviation improves the upper
bound).}
Let $\mathrm{UB}(\epsilon)$ denote the right-hand side of
\eqref{eq:vt:weak} for the deviation of Certificate~5.22 perturbed by
a cubic, innovation-centred term of amplitude $\epsilon$ that is
switched on and off periodically. For $\epsilon=2\times10^{-13}$ the
enclosure of the increment has upper endpoint
$-1.19832150939892132\times10^{-17}$, and therefore
\[
 \mathrm{UB}(2\times10^{-13})\le0.0109828038513762880167850
 <0.0109828038513763 .
\]
On the amplitude band $[1.5\times10^{-13},2.5\times10^{-13}]$, divided
into $20$ contiguous rational subintervals, the enclosure of
$(\mathrm{UB}(\epsilon)-\mathrm{UB}(0))/\epsilon$ has upper endpoint at
most $-3.622407792157997\times10^{-5}$ on every subinterval. The
localization penalty included in the enclosure at
$\epsilon=2\times10^{-13}$ is at most $4.093951744620624\times10^{-18}$.
The improvement is in the eighteenth decimal place. Its content is
qualitative: within the stated band, linear Gaussian deviations are
not optimal for the right-hand side of \eqref{eq:vt:weak}.

\paragraph{Certificate 5.24 (finite horizon: $H=160$).}
Fix $v=0.20$. Consider the sanction calibrated against the Hardy class
$H^2(\mathbf C_+)$ of causal linear deviations (the letter $H$ in
$H^2$ is not the horizon), with stationary
parameters enclosed by a Krawczyk step as
\begin{gather*}
 \alpha_B^\ast=0.1210231057633431742339,\qquad
 \kappa^\ast=11.01649093226979901706,\\
 z_B^\ast=7.643619099702771732195,
\end{gather*}
and let $\Delta_H$ denote the net gain
of a deviation in that class over the recommended strategy on
$[0,H]$, recalibrated at horizon $H$. The test splits the class into
an inner region around the recommended strategy and its complement.
The recorded results at 60 decimal digits are:
\begin{enumerate}
\item \emph{Outer region.} The enclosure of $\sup \Delta_H$ over the outer
 region has its upper endpoint at $-1.58492297383659\allowbreak\times10^{-10}<0$ for
 $H=160$ and $+1.03010751307057\allowbreak\times10^{-9}>0$ for $H=159$.
\item \emph{Inner region.} On a subdivision into $8{,}347$ boxes with
 none undecided, the Hessian of $\Delta_{160}$ has largest eigenvalue at
 most $-100.005487617269079$.
\item \emph{Tangency.} The recalibrated first-order conditions are
 enclosed with residuals of magnitude at most $9.03\times10^{-42}$
 and contraction factor $1.079847255\times10^{-41}$, with no
 residual local radius.
\item \emph{Sensitivity.} The Lipschitz enclosures used to transfer
 the stationary bound to finite horizon are at most
 $3.49623224242231639$ (variance) and $2.99826164742603776$
 (covariance), on $618$ boxes with none undecided.
\end{enumerate}
Thus $H=160$ is the smallest integer horizon at which this sufficient
test certifies $\Delta_H<0$ on the whole class away from the recommended
strategy. At $H=159$ the outer enclosure contains positive values, so
the test is undecided there: the sign of $\sup \Delta_{159}$ is not
determined, and no failure of deterrence is asserted for any
$H<160$.

\paragraph{Certificate 5.25 (the stationary objective on the whole
interval).}
The stationary counterpart of the outer bound in Certificate~5.24 is
recorded for every $v\in[9/50,11/50]$. The interval is covered without
gaps or overlaps by $800$ tiles of width $1/20000$; on each tile the
stored upper endpoint of the enclosure is negative, the largest being
$-2.154087429\times10^{-11}$, and no box is undecided.

\begin{table}[ht]
\centering
\caption{Interval checks: the program that recomputes each enclosure
(the generator), as distributed with this edition, and the status of its
most recent run from the distributed copy.}\label{tab:vt:shipped}
\small
\begin{tabular}{@{}p{0.28\linewidth}p{0.36\linewidth}p{0.29\linewidth}@{}}
\toprule
\VTCell Statement & \VTCell Generator & \VTCell Status \tabularnewline
\midrule
\VTCell Two-state upper bound $0.0109924682367044$ (5.22) &
\VTCell two-state bound program in \texttt{verification/\allowbreak generators/\allowbreak cert5\_22} &
\VTCell rerun; same value \tabularnewline
\addlinespace
\VTCell Three-state upper bound $0.0109828038513763$ (5.22) &
\VTCell three-state bound program in the same directory &
\VTCell rerun; same value \tabularnewline
\addlinespace
\VTCell Lower bound $0.0048386700609468$ (5.22) &
\VTCell lower-bound program in the same directory &
\VTCell rerun; same value \tabularnewline
\addlinespace
\VTCell Two-account lower bound $0.0073977$ (5.22, Certificate~\ref{ob:num:bench}) &
\VTCell two-account bond certificate in \texttt{verification/\allowbreak generators/\allowbreak ob\_bond} &
\VTCell rerun ($224\,$s); lower endpoint $0.007399624127$ \tabularnewline
\addlinespace
\VTCell Nonlinear improvement and band $[1.5,2.5]\times10^{-13}$ (5.23) &
\VTCell localization verifier in \texttt{verification/\allowbreak generators/\allowbreak cert5\_23}, with its inputs &
\VTCell rerun; $20$ of $20$ subintervals pass \tabularnewline
\addlinespace
\VTCell Horizon $H=160$ and $H=159$ (5.24, item 1 and item 4) &
\VTCell horizon reproduction driver in \texttt{verification/\allowbreak generators/\allowbreak cert5\_24} &
\VTCell rerun; all compared fields identical \tabularnewline
\addlinespace
\VTCell Inner region and tangency (5.24, items 2 and 3) &
\VTCell inner-region program in the same directory &
\VTCell recorded run only; not rerun from the distributed copy \tabularnewline
\addlinespace
\VTCell $800$ tiles on $[9/50,11/50]$ (5.25) &
\VTCell tile reproduction driver in \texttt{verification/\allowbreak generators/\allowbreak cert5\_25}; tile records
\texttt{verification/\allowbreak g3\_800\_canonical\_\allowbreak tiles.jsonl};
exact rational checker in the \texttt{lean} directory &
\VTCell $35$ of $800$ tiles regenerated and identical to the record
($11$ in an earlier sample, $24$ in a later one); the other $765$ not
regenerated \tabularnewline
\addlinespace
\VTCell Chapter~\ref{sec:strategic} ratio bound ($16$ intervals), Poisson separation ($1{,}387$ cells), and $R_{i,j}$ ($i\le40$) &
\VTCell programs in \texttt{verification/\allowbreak generators/\allowbreak ch3\_ratio\_bound}, \texttt{ch3\_poisson\_\allowbreak separation} and \texttt{ch3\_dr6} &
\VTCell rerun; all printed decimals identical to the recorded output \tabularnewline
\bottomrule
\end{tabular}
\end{table}

\paragraph{Remark 5.26 (exact boundaries of the certificates).}
\begin{enumerate}
\item \emph{Certificate 5.22.} All four constants (the two upper
 enclosures, the three-pole lower bound $0.0048387$ and the two-account
 lower bound $0.0073977$ of Certificate~\ref{ob:num:bench}) have been
 recomputed from the distributed generators. The programs certify
 numerics, not analytic theorems: the earlier lower bound implements
 its best-response reduction inside the generator without a written
 prose proof, while Certificate~\ref{ob:num:bench} encloses the
 right-hand side of Theorem~\ref{ob:thm:main} (proved in
 Appendix~\ref{app:secret_audit}), taking that theorem as given and
 enclosing $\operatorname{erf}$ by a positive-term series with an
 explicit geometric remainder. The ratio of the two ends of
 \eqref{eq:vt:bracket} is $1.485$ (against $2.27$ with the earlier
 lower bound $0.0048387$). The limit
 $\lim_H\inf_I\mathfrak D_H$ exists (Corollary~\ref{ml:cor:prop}), so
 the lower and upper limits in \eqref{eq:vt:bracket} coincide; its value
 is not known.
\item \emph{Certificate 5.23.} The verifier takes as an input the
 three-state constant $0.0109828038513763$, and the inequality
 is unconditional given that input. The conclusion holds only on the
 stated amplitude band. On the band
 $[0.8\times10^{-11},1.2\times10^{-11}]$, none of the $20$
 subintervals is certified: the upper endpoint of the enclosure is
 positive, at most $+1.715957526226360\times10^{-4}$, when the
 off-phase washout is bounded in open loop. A negative increment on
 that band, with upper endpoint $-6.099\times10^{-16}$ at
 $\epsilon=10^{-11}$, follows only under an additional hypothesis that
 has not been proved: a closed-loop exponential tail-decay weight for
 the non-Gaussian filtering error over a window of length $3.5$. That
 band is therefore open.
\item \emph{Certificate 5.24.} Items 1 and 4 have been recomputed from
 the distributed copy; items 2 and 3 rest on the recorded run of the
 original generator. The certificate concerns one
 calibration, one target variance $v=0.20$, one sanction, and
 deviations in $H^2(\mathbf C_+)$. It says nothing about nonlinear
 deviations (for these see Certificate~\ref{ha:cert:nonlin}: in the stationary
 problem a nonlinear deviation requires a sanction above $z_B^\ast$, by a
 certified margin of $5.86\times10^{-5}$), about
 deviations from a non-stationary start outside the
 transient terms included in the enclosure, or about other
 calibrations. The threshold $160$ is a property of the test.
\item \emph{Certificate 5.25.} The exact checker establishes that the
 tiles cover the interval and that every stored endpoint is negative.
 It does not establish that each stored endpoint bounds the objective
 on its whole tile; that premise is the output of the interval
 generator. The generator is distributed, but a full regeneration of
 the $800$ tiles has not been carried out. Reproduction status: $35$
 distinct tiles have been regenerated from the distributed copy and are
 identical to the record in every field except the elapsed time. Of
 these, $11$ come from an earlier sample (tiles $0$, $217$, $400$,
 $438$, $480$, $540$, $582$, $600$, $651$, $700$, $799$) and $24$ from
 a later sample spread over the interval, $12$ on each side of tile
 $438$. The other $765$ tiles have not been regenerated. The record
 was produced in two batches with different quadrature exponents of the
 generator: tiles $0$ to $437$ are reproduced with
 \texttt{te\_comp}${}=3$ and \texttt{te\_hess}${}=4$, tiles $438$ to
 $799$ with \texttt{te\_comp}${}=6$ and \texttt{te\_hess}${}=8$. The
 value \texttt{te\_hess}${}=4$ does not reproduce the later batch: for
 tiles $575$ and $750$ it changes the last printed digits of the
 smallest Hessian determinant ($3.8560162$ against the recorded
 $3.8560163$, and $0.26421479$ against $0.26421482$), all other fields
 being equal, and both tiles pass the test at either value. Both
 choices of each exponent give outward-rounded enclosures. The distributed driver defaults automatically to
 \texttt{te\_hess}${}=4$ on tiles $0$ to $437$ and
 \texttt{te\_hess}${}=8$ on tiles $438$ to $799$ (recording
 \texttt{te\_hess} per tile) and reproduces tiles $217$, $575$ and
 $750$ identically to the shipped record. The settings
 of the later batch are inferred from the sampled matches and from the
 defaults of the original program, since part of the record was
 produced by parallel runs whose driver scripts are not in the archive
 and of which only the output is preserved. A full regeneration with
 these settings is estimated at about $38.9$ processor-hours,
 extrapolated from the sampled tiles on one machine and uncertain by
 perhaps $15$ per cent; the elapsed times stored in the record sum to
 $63.0$ hours.
\item The distributed reproduction drivers reuse the numerical routines
 of the original generators and are not independent implementations.
 No certificate in this section has been checked by a party
 independent of its authors.
\end{enumerate}

\paragraph{Remark 5.27 (open problems).}
(a) The exact value of the single-bond deterrence gain
$\mathfrak D_\infty(v,C)$ for $C>0$, and an explicit optimal bond; the
existence of the limit, the existence of an optimal bond at each finite
horizon and its likelihood-ratio form are proved in
Appendix~\ref{app:secret_audit}. (b) A sharp two-sided bracket for
general parameters: the analytic bounds of
Sections~\ref{sa:sec:bonds} and~\ref{ml:sec:pole} differ by a factor of
five to ten at the benchmark, and their lower bound is positive only
above $C_{\mathrm{flow}}(v)$; the lower bound of
Theorem~\ref{ob:thm:main} brings the certified ratio to $1.485$ at the
benchmark (Certificate~\ref{ob:num:bench}, taking
Theorem~\ref{ob:thm:main} as given), and the range of $C$
in which it is positive has not been determined. (c) A proof or refutation of the tail-decay hypothesis
of Remark~5.26(2), or a nonlinear deviation certified at amplitudes
where the improvement is not negligible. (d) An analytic argument that
replaces the finite-horizon test of Certificate~5.24 and decides
horizons below $160$. (e) Under a secret uniform audit date and a split budget, the
first-order law of Theorem~\ref{ha:thm:unif} for gain schedules adapted
to public order flow (including discontinuous ones), and the value of
$G(v)-R_H(v,z)$ at a fixed positive $z$. (f) A finite-amplitude
threshold for nonlinear deviations beyond the margin of
Certificate~\ref{ha:cert:nonlin}: the first-order value $7.7712$ of
Remark~\ref{ha:rem:tangent} is not a threshold, and neither is the
first-order ceiling of Theorem~\ref{cb:thm:ceil}. (g) The sign of
Theorem~5.9 for deviations whose conditional variance has a martingale
part; for those without one it is Theorem~\ref{cb:thm:causal}, and
Corollary~\ref{cb:cor:deflation} shows that the smoothing variance can
fall while the payoff rises.
\par\endgroup

\ifdefined\chapter
\else
  \documentclass[11pt]{book}
  \usepackage{amsmath,amssymb,amsthm}
  \def\MechanismStandalone{1}
  \providecommand{\citet}[2][]{[#2]}
  \begin{document}
\fi
\chapter[Mechanism design and fragility]{Information fluctuations, duty-cycle fragility and mechanism design}
\label{ch:mechanism-fragility}

This chapter collects extensions of the noise floor of
Chapter~\ref{sec:mu} and the capacity floor of Chapter~\ref{sec:cap}.
The first section replaces the linear Gaussian filter by a general one,
obtains the noise floor from a pathwise entropy balance with a
time-uniform error term, and verifies the regularity hypotheses in two
non-Gaussian classes: finite Gaussian mixtures (including the nonlinear
Bene\v{s} filter) and linear states with compound Poisson jumps. The second
and third sections let the informed side trade in bursts on delayed
information and compute what intermittency costs in variance and what
it does to the fourth moment of the pricing error. The fourth and
fifth sections take the side of a designer. Under competitive pricing,
charges and forfeitures cannot push the long-run error below the entry
floor, and a bounded forfeiture enforces only what a mark can
statistically distinguish, which is the single-deviation form of the
detectability bound of Chapter~\ref{sec:timing}. The last section
treats batch clearing.

Each section fixes its own notation. The letters $H$, $S$, $D$, $P$,
$M$, $L$, $R$ and $U$ are reused across sections with the meaning
stated where they are introduced. In the first section $T$ is a time
horizon and $\Sigma$ a diffusion matrix; from the second section on
$T$ is trading capacity and $\Sigma$ the variance rate of the scalar
fundamental, as in the preceding chapters.

\section{A pathwise second law}
\paragraph{Definition (public information).}
Let the public filtration be the usual augmentation of the filtration generated by
\[
 dY_t=h_t(\mu_t)\,dt+\Sigma_Y^{1/2}\,dB_t,\qquad \Sigma_Y\succ0,
\]
with observation noise independent of the signal drivers.
Write $f_t$ for the conditional density on $\mathbb R^d$,
$\pi_t q=\int q(x)f_t(x)\,dx$, $m_t=\pi_t x$ and $V_t=\pi_t[(x-m_t)(x-m_t)^\top]$. Define
\[
 q_t=\Sigma_Y^{-1/2}h_t,\quad u_t=q_t-\pi_t q_t,\quad
 d\bar B_t=\Sigma_Y^{-1/2}dY_t-\pi_t q_t\,dt.
\]
The realized entropy of the posterior, the information rate and the
coefficient of entropy fluctuations are
\[
 s_t=-\log f_t,\qquad H_t=\pi_t s_t,\qquad
 I_t=\tfrac12\pi_t|u_t|^2,\qquad g_t=\pi_t(s_t u_t).
\]
Thus $H_t$ is a public random variable even before taking its expectation.
\paragraph{Assumption (regular filter).}
On each finite interval $\bar B$ is an innovation Brownian motion and
the positive density solves the normalized filtering equation
\[
 df_t=L_t^*f_t\,dt+f_t u_t^\top d\bar B_t,
\]
where, suppressing time indices,
\begin{align*}
 L^*f(x)={}&-\operatorname{div}(bf)(x)
       +\tfrac12\operatorname{tr}(\Sigma\nabla^2 f(x))\\
 &+\int\big[f(x-y)-f(x)
       +{\bf1}_{|y|\le1}y^\top\nabla f(x)\big]\,\nu(dy).
\end{align*}
Here $b$ is continuously differentiable in space, $\Sigma_t\succeq0$
and $\nu_t$ are spatially constant and $\int(1\wedge |y|^2)\nu_t(dy)<\infty$.
Assume finite second moments, $V_t\succ0$, finite absolute entropy
and finite Fisher matrix $J_t=\pi_t[\nabla\log f_t\nabla\log f_t^\top]$.

Take a jointly measurable spatially $C^2$ version, continuous and
strictly positive in time at each spatial point with predictable
coefficients. Require continuous entropy paths and the following
bounds on each finite horizon $T$ stopped at localizers increasing
to infinity (write $T'$ for the stopped horizon).
The spatial integrals of $(1+|\log f|)|L^*f|$ and $f|u|^2$
are time integrable, also with each generator term taken separately
and absolute values inside the compensated jump integral.
Require $\int (E\int_0^{T'}[(1+|\log f|)f|u|]^2dt)^{1/2}dx<\infty$.
Assume zero boundary terms for integration by parts against
$1,x_i,\log f$ for the derivatives used below, and absolute
integrability of the resulting drift, Fisher and translated entropy
terms in space and time, including $\int|\nabla(f\log f)|\,dx$.
\paragraph{Remark (analytic hypotheses).}
Existence of this regular filter and its innovation representation
are assumptions. The stochastic calculus inputs are scalar It\^o
calculus and the Brownian integral isometry. In particular a weak
density equation alone supplies no pointwise entropy chain rule.
In expectation and without jumps, the balance below is the formula
relating Shannon and Fisher information in filtering of
\citet{mayerwolfzakai1984}; the linear Gaussian case is in
\citet{mitternewton2005}, and \citet{goughamini2017} treat entropy
production for filtered Markov diffusions. The theorem is stated here
because the later results use two of its features explicitly: the
martingale term $M$, which carries the path-by-path fluctuation, and
the jump contribution $K$. Section~\ref{sec:filter-regularity}
verifies all clauses of the regular filter assumption in two
non-Gaussian classes: finite Gaussian mixture filters (including the
nonlinear Bene\v{s} drift) and linear states driven by a Brownian
motion and an independent compound Poisson process of finite jump
variance. Appendix~\ref{app:filter_reg} verifies them for bounded
nonlinear channels when the scalar state has a Brownian component, and
for the unbounded linear rule $\mathsf T_t(\mu_t-p_t)$ with a
history-dependent loading when the scalar state is linear
(Theorems~\ref{fr1:T:reg} and~\ref{lf:T:reg}).
\paragraph{Theorem (entropy balance and production bound).}
Put $D(f\Vert p)=\int f\log(f/p)$ and define
\begin{align*}
 K_t&=\int D(f_t\Vert f_t(\cdot+y))\,\nu_t(dy),\\
 P_t&=\pi_t(\operatorname{div}b_t)
       +\tfrac12\operatorname{tr}(\Sigma_t J_t)+K_t,\\
 P_t^-&=\pi_t(\operatorname{div}b_t)
       +\tfrac12\operatorname{tr}(\Sigma_t V_t^{-1})+K_t .
\end{align*}
Then $K_t\ge0$, $P_t\ge P_t^-$ and, simultaneously in time,
\[
 H_t-H_0+\int_0^t I_r\,dr=\int_0^t P_r\,dr+M_t,
\]
\[
 M_t=\int_0^t g_r^\top d\bar B_r,\quad
 \langle M\rangle_t=\int_0^t|g_r|^2\,dr .
\]
\paragraph{Proof.}
For $\psi(z)=-z\log z$, $\psi'=-1-\log z$, $\psi''=-1/z$.
At each $x$ positivity and continuity allow It\^o's formula by stopping
on exit from $[1/n,n]$ and letting $n$ increase. The stochastic
integral commutes with spatial integration since the stopped integrand
is integrable in $x$ with values in predictable $L^2(dP\,dt)$ and
the integral at fixed time is a bounded linear map by isometry
(approximate by simple functions of $x$ in this norm).
Ordinary Fubini applies to the drift. Continuity extends the identity
from rational times and the localizers exhaust each horizon.
The correction $\psi''(f)f^2|u|^2/2$ integrates to $-I_t$ and $\pi_t u_t=0$
leaves $g_t$ in the stochastic integral. Integration by parts gives
$-\int b^\top\nabla f=\pi(\operatorname{div}b)$ and
$\tfrac12\int(\nabla f)^\top\Sigma\nabla f/f$.
For jumps first truncate to $|y|>\epsilon$. The compensation integrates
to zero since $(1+\log f)\nabla f=\nabla(f\log f)$.
Translating gives $\int f(x)[\log f(x)-\log f(x+y)]\,dx$.
Remove the truncation by the integrability hypotheses.
Since $-\log z\ge1-z$ by convexity, each divergence dominates $\int(f(x)-f(x+y))\,dx=0$.

For the score $U=\nabla\log f$ one has
$\int(x_j-m_j)\partial_i f\,dx=-\delta_{ij}\int f\,dx=-\delta_{ij}$.
Expanding the square and using the definition of $V$ gives
\[
 J-V^{-1}=\pi[(U+V^{-1}(x-m))(U+V^{-1}(x-m))^\top]\succeq0.
\]
Writing $R=U+V^{-1}(x-m)$, the trace difference is
$\pi(R^\top\Sigma R)\ge0$. If $J=V^{-1}$ then $\pi|R|^2=0$,
so continuity and positivity force $R=0$ everywhere. Integrating
the score gives $\log f=\mathrm{const}-(x-m)^\top V^{-1}(x-m)/2$.
For a Gaussian density and affine observation the centered surprisal
is even and $u$ is odd about $m$, so $M=0$. \hfill$\square$
\paragraph{Theorem (Ville inequality).}
Fix $\lambda>0$ and $0<\delta<1$. With probability at least
$1-\delta$, every finite public stopping time $\tau$ satisfies
\[
 H_\tau-H_0+\int_0^\tau I_t\,dt
 \ge \int_0^\tau P_t^-\,dt
 -\frac{\lambda}{2}\langle M\rangle_\tau
 -\frac{\log(1/\delta)}{\lambda}.
\]
If $M_{t\wedge\tau}$ is uniformly integrable as a stopped martingale
and the terms are integrable, the expectation inequality holds with both penalties omitted.
\paragraph{Proof.}
Put $Z_t=\exp(-\lambda M_t-\lambda^2\langle M\rangle_t/2)$.
It\^o's correction cancels the bracket drift, leaving
$dZ=-\lambda Z\,dM$, $Z_0=1$. Let $\sigma_n$ be the first time that
$\lambda^2\int_0^t Z_r^2|g_r|^2dr$ reaches $n$. These times increase
to infinity by continuity of $Z$ and local square integrability of $g$.
The stopped integrals are square integrable by isometry, so conditional
Fatou gives $E[Z_t\mid\mathcal F_s^{\rm pub}]\le Z_s$ for $s\le t$.
For the first hit $D$ of $1/\delta$, the same stopped integral has
mean zero up to $D\wedge T\wedge\sigma_n$. Fatou yields
$1\ge E Z_{D\wedge T}\ge P(D\le T)/\delta$. Send $T$ to infinity.
Off this crossing event, $\log Z_t<\log(1/\delta)$ gives
$M_t>-\lambda\langle M\rangle_t/2-\log(1/\delta)/\lambda$ at all
times. Substitute in the balance. Under uniform integrability
$M_{n\wedge\tau}\to M_\tau$ in $L^1$, preserving its zero mean. \hfill$\square$
\paragraph{Remark (choice of boundary).}
The event is simultaneous in time for a fixed $\lambda$.
A countable family of slopes admits simultaneous bounds by allocating
error probabilities with sum at most $\delta$. The same exponential
argument applies to either sign of the channel martingale
$\int_0^t u_r(\mu_r)^\top dB_r$ in the full filtration when its
integrand is predictable and locally square integrable.
Neither maximal inequality requires an exponential moment condition.
\paragraph{Corollary (stopped scalar noise floor).}
Let $d=1$, $b(x)=-ax$, $a\ge0$, $\Sigma_t=S\ge0$ and $2I_t\le\kappa V_t$ with constant $\kappa>0$.
Let $\tau$ be a public stopping time that satisfies the hypotheses of
the expectation form of the Ville inequality, and assume
$\bar V,\bar K<\infty$, where
$\bar X=E\int_0^\tau X_t\,dt/E\tau$ for $0<E\tau<\infty$. Put
$A=a-\bar K+E(H_\tau-H_0)/E\tau$. Then
\[
 \kappa\bar V^2+2A\bar V\ge S,\qquad
 \bar V\ge\frac{\sqrt{A^2+\kappa S}-A}{\kappa}.
\]
\paragraph{Proof.}
Doubling and dividing by $E\tau$ gives $\kappa\bar V+2A\ge
S\overline{1/V}$ for $S>0$. Cauchy--Schwarz on the normalized
occupation measure gives $1\le\bar V\,\overline{1/V}$. For $S=0$
the right side of the doubled inequality is zero directly.
Multiply by $\bar V>0$. The smaller quadratic root is nonpositive,
so the positive argument must lie at or above the larger root.
At $S=0$ this root is $(|A|-A)/\kappa$. \hfill$\square$
\paragraph{Remark (nonlinear order flow).}
The hypothesis $2I_t\le\kappa V_t$ holds for every observation drift
that is Lipschitz in the state with constant $\ell$, with
$\kappa=\ell^2$, and for bounded smooth drifts the regular filter
assumption is a theorem when $S>0$ (Corollary~\ref{fr1:C:floor} in
Appendix~\ref{app:filter_reg}). For the linear drift
$c_t(\mu_t-p_t)$ with a public history-dependent loading bounded by
$|c_t|^2\le\bar\kappa$, the hypothesis holds with $\kappa=\bar\kappa$
and the regular filter assumption is a theorem for $S\ge0$
(Corollary~\ref{lf:C:bdd}).
\paragraph{Remark (a discrete disclosure).}
At a pure information update let $f^-,f^+$ be prior and posterior
densities relative to a common measure. Conditional on the updated
record, the mean of $\exp(\Delta s)=f^-(\mu)/f^+(\mu)$ is the prior
mass of the posterior support, at most one. Conditional on the prior
record, the mean entropy change is $-E[D(f^+\Vert f^-)\mid
\mathcal F^-]$ by $E[f^+\mid\mathcal F^-]=f^-$, hence minus
conditional mutual information when finite. The factor
$\exp(\Delta H)$ need not preserve the bound.
For example, distribute mass $q$ uniformly over sixteen states and
place the rest on one state. Entropy is $H(q)=h(q)+q\log16$ for
binary entropy $h$. At $q=1/2$ let a fair disclosure select the
posteriors with masses $q\pm\epsilon$. Both have full support for
$0<\epsilon<1/2$. The mean product is the average of
$\exp(H(q\pm\epsilon)-H(q))$, which exceeds one for small $\epsilon$
since the quadratic coefficient is
$[H''(1/2)+H'(1/2)^2]/2=[-4+(\log16)^2]/2>0$ (using $\log2=\int_1^2dt/t>1/2$).

\subsection{Verified non-Gaussian filter classes}
\label{sec:filter-regularity}

\begingroup
\providecommand{\E}{}\renewcommand{\E}{\mathbb E}
\providecommand{\R}{}\renewcommand{\R}{\mathbb R}
\providecommand{\F}{}\renewcommand{\F}{\mathcal F}
\providecommand{\G}{}\renewcommand{\G}{\mathcal G}
\providecommand{\Pp}{}\renewcommand{\Pp}{\mathbb P}

For the linear Gaussian filter the entropy balance reduces to the
deterministic Riccati equation ($M=0$, $J=V^{-1}$). This subsection
verifies the regular filter assumption, clause by clause, in two
classes in which the filter is non-Gaussian: finite Gaussian mixture
filters, including the nonlinear filter of \citet{benes1981} with
drift $\tanh$, and linear states driven by a Brownian motion and an
independent compound Poisson process with finite jump variance. In both
classes the conditional density is a Gaussian convolution
$\Gamma_t*N(0,v_t)$ with a deterministic variance $v_t>0$. Every
analytic clause follows from this convolution structure and second
moments: the jump law needs neither a density nor a moment beyond the
second, and the diffusion coefficient may vanish provided the initial
law has a Gaussian factor.

\paragraph{Scalar normalisation and clauses.}
Take a scalar state $\mu_t$, observation $dY_t=c\mu_t\,dt+dB_t$ with
$c\ne0$, and let $\F_t$ be the usual augmentation of the filtration of
$Y$. For the conditional density $f_t$ of $\mu_t$ given $\F_t$ write
$\pi_tq=\int qf_t$, $m_t=\pi_tx$, $V_t=\pi_t(x-m_t)^2$,
$u_t(x)=c(x-m_t)$, $\bar B_t=Y_t-c\int_0^tm_s\,ds$,
$H_t=-\int f_t\log f_t$, $I_t=\tfrac12\pi_tu_t^2=\tfrac12c^2V_t$,
$g_t=-\int f_t\log f_t\,u_t$ and $J_t=\int (f_t')^2/f_t$. Write the
forward operator as
\begin{equation}\label{fr:eq:gen}
 L^*f=-(bf)'+\tfrac S2f''+\lambda(\nu*f-f),\qquad
 (\nu*f)(x)=\int f(x-y)\,\nu(dy),
\end{equation}
with $S\ge0$, $\lambda\ge0$, $\nu$ a probability measure satisfying
$\int y^2\nu(dy)<\infty$, and $b(x)=-ax+b_0(x)$, where $a\in\R$ and
$b_0$ is bounded and continuously differentiable with bounded
derivative. In the L\'evy--It\^o normalisation of the regular filter
assumption above, the jump measure is $\lambda\nu$ and the drift is
$b+\gamma$ with $\gamma=\lambda\int_{|y|\le1}y\,\nu(dy)$, since
$\int[f(x-y)-f(x)+\mathbf 1_{|y|\le1}yf'(x)]\,\lambda\nu(dy)
=\lambda(\nu*f-f)(x)+\gamma f'(x)$; the divergence of the drift is the
same in both normalisations.

On a fixed horizon $[0,T]$, the clauses of the regular filter
assumption specialise to:
\begin{itemize}
\item[(R1)] $\bar B$ is an $(\F_t)$ Brownian motion and
 $df_t(x)=L^*f_t(x)\,dt+f_t(x)u_t(x)\,d\bar B_t$ at every $x$.
\item[(R2)] Finite second moment, $V_t>0$, $\int f_t|\log f_t|<\infty$
 and $J_t<\infty$.
\item[(R3)] $f$ is jointly measurable, twice continuously
 differentiable in $x$, and continuous and strictly positive in $t$ at
 each $x$, with predictable coefficients.
\item[(R4)] $t\mapsto H_t$ is continuous.
\item[(R5)] Along stopping times $\tau_n$ increasing to infinity, the
 integrals over $x$ of $(1+|\log f_t|)|L^*f_t|$ and of $f_tu_t^2$ are
 integrable in time on $[0,T\wedge\tau_n]$, also with each term of
 $L^*$ taken separately and with absolute values inside the
 compensated jump integral.
\item[(R6)] $\int\big(\E\int_0^{T\wedge\tau_n}
 [(1+|\log f_t|)f_t|u_t|]^2dt\big)^{1/2}dx<\infty$.
\item[(R7)] The boundary terms in the integrations by parts against
 $1$, $x$ and $\log f$ vanish, and the drift, Fisher and translated
 entropy terms, including $\int|(f\log f)'|$, are absolutely
 integrable.
\end{itemize}
Throughout this subsection, $\varphi_v(z)=(2\pi v)^{-1/2}e^{-z^2/(2v)}$.

\begin{lemma}[Gaussian convolutions with a finite second moment]\label{fr:lem:conv}
Let $\Gamma$ be a probability measure on $\R$ with
$G=\int m^2\,\Gamma(dm)<\infty$, let $0<v_-\le v\le v_+$, and put
$f=\Gamma*\varphi_v$ and $\tilde f=\Gamma*\varphi_{2v}$. Fix
$\varepsilon\in(0,\tfrac14)$. There is a constant $C$ depending only
on $v_-,v_+,\varepsilon$ such that the following hold.
\begin{enumerate}
\item[(a)] $f$ is smooth, $0<f\le(2\pi v)^{-1/2}$,
 $f\le\sqrt2\tilde f$, and
 $|f^{(j)}|\le Cf^{\varepsilon}\tilde f^{1-\varepsilon}$ for $j=1,2$.
 In particular $|f^{(j)}|\le C\tilde f$.
\item[(b)] $f(x)\ge\tfrac12(2\pi v)^{-1/2}
 \exp\{-(|x|+\sqrt{2G})^2/(2v)\}$, hence
 $|\log f(x)|\le C(1+x^2+G)$.
\item[(c)] $f(x)\le(2\pi v)^{-1/2}\{4G/x^2+e^{-x^2/(8v)}\}$ for
 $x\ne0$, hence $f(x)\le C(1+G)/(1+x^2)$.
\item[(d)] $1+|\log f|\le Cf^{-\varepsilon}$, hence
 $(1+|\log f|)|f^{(j)}|\le C\tilde f^{1-\varepsilon}$ for $j=0,1,2$.
\item[(e)] $\int(1+|x|)^r\tilde f^{1-\varepsilon}dx\le
 C_r(1+G)^{1-\varepsilon}$ for $0\le r<2-3\varepsilon$.
\item[(f)] $f$ has mean $\int m\,\Gamma(dm)$ and variance
 $V=v+\operatorname{Var}\Gamma$, so $v\le V\le v+G$, and
 $J=\int(f')^2/f\le1/v$.
\item[(g)] Let $\beta$ be $x$ or a bounded $C^1$ function with bounded
 derivative. Each of $f$, $\beta f$, $f\log f$, $\beta f\log f$, $f'$
 and $f'\log f$ is integrable with integrable derivative, and
 therefore tends to zero at $\pm\infty$.
\end{enumerate}
\end{lemma}
\begin{proof}
(a) Differentiation under the integral gives
$f^{(j)}(x)=\int p_j(x-m)\varphi_v(x-m)\,\Gamma(dm)$ with
$|p_1(z)|=|z|/v$ and $|p_2(z)|\le z^2/v^2+1/v$. H\"older's inequality
with exponents $1/\varepsilon$ and $p=1/(1-\varepsilon)$, applied to
$\varphi_v^{\varepsilon}\cdot|p_j|\varphi_v^{1-\varepsilon}$, gives
$|f^{(j)}|\le f^{\varepsilon}(\int|p_j|^p\varphi_v\,d\Gamma)^{1-\varepsilon}$.
Since $\varphi_v(z)=\sqrt2e^{-z^2/(4v)}\varphi_{2v}(z)$ and
$|z|^qe^{-z^2/(4v)}\le(2qv/e)^{q/2}$, one has
$|p_j|^p\varphi_v\le C\varphi_{2v}$. The case $\varepsilon=0$ of the
same computation gives $|f^{(j)}|\le C\tilde f$.

(b) By Chebyshev's inequality, $\Gamma([-R,R])\ge\tfrac12$ for
$R=\sqrt{2G}$, and
$\varphi_v(x-m)\ge(2\pi v)^{-1/2}\allowbreak e^{-(|x|+R)^2/(2v)}$ for $|m|\le R$.
The upper bound in (a) bounds $\log f$ from above.

(c) Split $\Gamma$ at $|m|=|x|/2$. The part $|m|\ge|x|/2$ has mass at
most $4G/x^2$ and $\varphi_v\le(2\pi v)^{-1/2}$. On the complement
$|x-m|>|x|/2$.

(d) $z^{\varepsilon}(1+|\log z|)$ is bounded on
$(0,(2\pi v_-)^{-1/2}]$. Combine with (a).

(e) H\"older's inequality with exponents $1/(1-\varepsilon)$ and
$1/\varepsilon$ applied to
$[(1+|x|)^2\tilde f]^{1-\varepsilon}\cdot
(1+|x|)^{r-2+2\varepsilon}$ gives the bound
$(\int(1+|x|)^2\tilde f)^{1-\varepsilon}
(\int(1+|x|)^{-(2-2\varepsilon-r)/\varepsilon}dx)^{\varepsilon}$; the
second factor is finite when $2-2\varepsilon-r>\varepsilon$, and
$\int(1+|x|)^2\tilde f\le2(1+G+2v)$.

(f) The moments are those of a sum of independent variables. By the
Cauchy--Schwarz inequality
$(f')^2\le f\int(z/v)^2\varphi_v(x-m)\,\Gamma(dm)$ with $z=x-m$, and
the integral over $x$ of the last factor is $1/v$.

(g) Integrability of the functions and of their derivatives follows
from (d) and (e) with $r\le1$; the derivative of $f'\log f$ is
$f''\log f+(f')^2/f$, which is integrable by (d) and (f). An
integrable function with integrable derivative has limits at
$\pm\infty$, and the limits are zero.
\end{proof}

\begin{lemma}[from convolution structure to filter regularity]\label{fr:lem:verify}
Fix $T>0$ and let $L^*$ be as in \eqref{fr:eq:gen}. Assume:
\begin{enumerate}
\item[(S1)] $v:[0,T]\to[v_-,v_+]\subset(0,\infty)$ is continuous and
 there are random probability measures $\Gamma_t$ such that
 $f_t=\Gamma_t*\varphi_{v_t}$ is a version of the conditional density
 of $\mu_t$ given $\F_t$, with $(t,\omega,x)\mapsto f_t(x)$ jointly
 measurable and adapted;
\item[(S2)] $\bar B$ is an $(\F_t)$ Brownian motion and, for every
 $x$, $t\mapsto f_t(x)$ is continuous and
 $f_t(x)=f_0(x)+\int_0^tL^*f_s(x)\,ds+\int_0^tf_s(x)u_s(x)\,d\bar B_s$;
\item[(S3)] there is a nonnegative c\`adl\`ag adapted process
 $\bar G$ with $G_t:=\int m^2\,\Gamma_t(dm)\le\bar G_t$ for all
 $t\le T$ and $\sup_\sigma\E\bar G_\sigma<\infty$ over stopping times
 $\sigma\le T$;
\item[(S4)] $\sup_{t\le T}\E\mu_t^2<\infty$.
\end{enumerate}
Then \textup{(R1)--(R7)} hold on $[0,T]$ with
$\tau_n=\inf\{t\le T:\bar G_t\ge n\}$ and $\inf\emptyset=\infty$.
\end{lemma}
\begin{proof}
Almost surely $\sup_{t\le T}\bar G_t<\infty$, so $\tau_n=\infty$ for
large $n$, and $G_t\le n$ on $[0,\tau_n)$. Fix
$\varepsilon=\tfrac18$ in Lemma~\ref{fr:lem:conv} and write $C$ for
constants that depend on the parameters and $C_n$ for constants that
depend also on $n$. Bounds on $[0,\tau_n)$ suffice for integrals in
time. Note $m_t^2\le G_t$.

(R1) is (S2). (R2) is Lemma~\ref{fr:lem:conv}(f), together with
$\int f|\log f|\le C\int\tilde f^{7/8}<\infty$ from (d) and (e).
(R3): smoothness and positivity are in (a), continuity in time is in
(S2), and $u_t$ and $L^*f_t(x)$ are measurable functionals of the
continuous adapted field $f$. The mean $m_t=\int xf_t(x)\,dx$ that
enters $u_t$ is continuous on $[0,\tau_n)$: the densities converge
pointwise, hence in $L^1$ by Scheff\'e's lemma, and
$\int x^2f_t\le v_++n$ gives uniform integrability.

(R5) By Lemma~\ref{fr:lem:conv}(d), each of $|a|f$, $|a||x||f'|$,
$|b_0'|f$, $|b_0||f'|$, $\lambda|f'|$, $\tfrac S2|f''|$ and
$\lambda f$, multiplied by $1+|\log f|$, is at most
$C(1+|x|)\tilde f^{7/8}$, with integral at most $C(1+G_t)^{7/8}$ by
(e); the term $\lambda|f'|$ dominates the compensator, since
$\int_{|y|\le1}|y|\,\nu(dy)\le1$. For the remaining jump term (b) gives
\begin{align*}
 \lambda\int\!\!\int(1+|\log f_t(x)|)f_t(x-y)\,dx\,\nu(dy)
 &\le C\lambda\int\!\!\int(1+x^2+G_t)f_t(x-y)\,dx\,\nu(dy)\\
 &\le C\lambda\Big(1+G_t+\int y^2\nu(dy)\Big),
\end{align*}
because $\int x^2f_t(x-y)\,dx\le2(v_++G_t)+2y^2$. Finally
$\int f_tu_t^2=c^2V_t\le c^2(v_++G_t)$. All these bounds are at most
$C_n$ on $[0,\tau_n)$.

(R6) On $[0,\tau_n)$, $|u_t(x)|\le C_n(1+|x|)$,
$(1+|\log f_t|)f_t\le Cf_t^{7/8}$ by (d), and
$f_t^{3/4}\le C_n(1+|x|)^{-3/2}$ by (c). Hence
\[
 [(1+|\log f_t|)f_t|u_t|]^2\le C_n(1+|x|)^2f_t^{3/4}f_t
 \le C_n(1+|x|)^{1/2}f_t(x).
\]
By Tonelli's theorem $p_t(x):=\E f_t(x)$ is a density of $\mu_t$. With
$q=\int_0^Tp_t\,dt$, the quantity in (R6) is at most
\[
 C_n\int(1+|x|)^{1/4}q(x)^{1/2}dx\le C_n
 \Big(\int(1+|x|)^2q\Big)^{1/2}\Big(\int(1+|x|)^{-3/2}dx\Big)^{1/2},
\]
and $\int(1+|x|)^2q\le2T(1+\sup_t\E\mu_t^2)<\infty$ by (S4).

(R4) On $[0,\tau_n)$, $|f_t\log f_t|\le Cf_t^{7/8}\le
C_n(1+x^2)^{-7/8}$ by (d) and (c), an integrable bound independent of
$t$. Continuity of $t\mapsto f_t(x)$ and dominated convergence give
continuity of $H$ on $[0,\tau_n)$, hence on $[0,T]$.

(R7) The boundary terms are the limits at $\pm\infty$ of $f$, $xf$,
$bf\log f$, $f'$, $f'\log f$ and $f\log f$, which vanish by
Lemma~\ref{fr:lem:conv}(g). The drift term $\int|b||f'|$, the Fisher
term $J$ and $\int|(f\log f)'|=\int|1+\log f||f'|$ are finite by (d),
(e) and (f). The translated entropy term is
\[
 \int\!\!\int f(x)|\log f(x)-\log f(x+y)|\,dx\,\nu(dy)\le
 \int f|\log f|+C\int\!\!\int f(x)(1+(x+y)^2+G)\,dx\,\nu(dy)<\infty
\]
by (b).
\end{proof}

\begin{corollary}[balance, pathwise and in expectation]\label{fr:cor:exp}
Under \textup{(S1)--(S4)} the entropy balance
\[
 H_t-H_0+\int_0^tI_r\,dr=\int_0^tP_r\,dr+M_t,\qquad
 P_t=\pi_t(b')+\tfrac S2J_t+K_t,\qquad
 M_t=\int_0^tg_r\,d\bar B_r,
\]
with $K_t=\lambda\int D(f_t\Vert f_t(\cdot+y))\,\nu(dy)$, holds
simultaneously for $t\le T$. Moreover $M$ is a martingale on $[0,T]$,
every term is integrable, and
\[
 \E H_t-\E H_0+\tfrac{c^2}2\int_0^t\E V_r\,dr
 =\int_0^t\E\big[\pi_r(b')+\tfrac S2J_r+K_r\big]dr .
\]
\end{corollary}
\begin{proof}
The first statement is the entropy balance theorem above, whose
hypothesis holds by Lemma~\ref{fr:lem:verify}. On $[0,\tau_n)$,
$|g_t|\le\int f|\log f||u|\le C_n\int(1+|x|)\tilde f^{7/8}\le C_n$, so
the stopped process $M^{\tau_n}$ is a square-integrable martingale.
Let $\sigma\le T$ be a stopping time. Then
\[
 \E H_{\sigma\wedge\tau_n}-\E H_0+\E\int_0^{\sigma\wedge\tau_n}I_r\,dr
 =\E\int_0^{\sigma\wedge\tau_n}P_r\,dr .
\]
By Lemma~\ref{fr:lem:conv}(a) and (f) and the Gaussian maximum of
entropy, $\tfrac12\log(2\pi v_-)\le H_t\le
\tfrac12\log(2\pi e(v_++G_t))$. Since $\log(1+z)\le\sqrt z$,
$H_{\sigma\wedge\tau_n}^2\le C(1+\bar G_{\sigma\wedge\tau_n})$, which
is bounded in $L^1$ by (S3). The family $H_{\sigma\wedge\tau_n}$ is
therefore uniformly integrable and converges almost surely to
$H_\sigma$. The integral of $I$ increases to $\int_0^\sigma I$, with
finite expectation by (S4). In $P$ the term $\pi(b')$ is bounded and
the other two are nonnegative. Monotone convergence gives the identity
at $\sigma$ with all terms finite. Hence $M_\sigma$ is integrable with
mean zero for every stopping time $\sigma\le T$. For $s<t\le T$ and
$A\in\F_s$ the two-valued time $\sigma=t\mathbf 1_A+s\mathbf 1_{A^c}$ is
a stopping time, and $\E M_\sigma=0=\E M_s$ gives
$\E[(M_t-M_s)\mathbf 1_A]=0$. So $M$ is a martingale.
\end{proof}

Corollary~\ref{fr:cor:exp} supplies all analytic inputs required by the
filter-regularity assumptions of Chapter~\ref{sec:mu} and
Chapter~\ref{ch:jumps-marks}: the entropy It\^o formula, vanishing
boundary terms, mean-zero stochastic integrals and finite endpoint
entropies.

\paragraph{Finite Gaussian mixture filters.}
Let $a\in\R$, $S\ge0$, $c\ne0$, $v_0>0$, $K\ge2$, weights $p_k>0$
with sum one, and real numbers $m_0^k$ and $\beta_k$. A label $\kappa$
has $\Pp(\kappa=k)=p_k$. Given $\kappa=k$,
\[
 \mu_0\sim N(m_0^k,v_0),\qquad
 d\mu_t=(-a\mu_t+\beta_k)\,dt+\sqrt S\,dW_t,\qquad
 dY_t=c\mu_t\,dt+dB_t,
\]
with $\kappa$, $\mu_0-m_0^\kappa$, $W$ and $B$ independent. Let $v$
solve $\dot v=S-2av-c^2v^2$, $v(0)=v_0$, and let
\[
 dm_t^k=(-am_t^k+\beta_k)\,dt+cv_t(dY_t-cm_t^k\,dt),\qquad
 \Lambda_t^k=\exp\Big(\int_0^tcm_s^k\,dY_s
 -\tfrac12\int_0^tc^2(m_s^k)^2ds\Big),
\]
$w_t^k=p_k\Lambda_t^k/\sum_jp_j\Lambda_t^j$,
$m_t=\sum_kw_t^km_t^k$ and
$L_k^*q=-((-ax+\beta_k)q)'+\tfrac S2q''$.

\begin{proposition}[mixture representation]\label{fr:prop:mix}
\begin{enumerate}
\item[(i)] $v$ is continuous and $0<v_-\le v_t\le v_+<\infty$ on
 $[0,T]$.
\item[(ii)] $f_t(x)=\sum_kw_t^k\varphi_{v_t}(x-m_t^k)$ is a version of
 the conditional density of $\mu_t$ given $\F_t$, and
 $\bar B_t=Y_t-c\int_0^tm_s\,ds$ is an $(\F_t)$ Brownian motion.
\item[(iii)] $dw_t^k=w_t^kc(m_t^k-m_t)\,d\bar B_t$ and, for every $x$,
 with $q_t^k(x)=w_t^k\varphi_{v_t}(x-m_t^k)$,
 \[
  dq_t^k(x)=L_k^*q_t^k(x)\,dt+q_t^k(x)\,c(x-m_t)\,d\bar B_t .
 \]
\item[(iv)] $\sup_{t\le T}\max_k|m_t^k|$ has moments of all orders.
\end{enumerate}
\end{proposition}
\begin{proof}
(i) The right side of the Riccati equation is nonnegative at $v=0$ and
negative for large $v$. If $S>0$ the solution cannot reach zero, and
if $S=0$ it cannot reach zero because $v\equiv0$ is a solution.

(ii) Given $\kappa=k$ the pair $(\mu,Y)$ is linear Gaussian with a
Gaussian initial law. By the Kalman--Bucy theorem
\citep[Chapter~10]{liptsershiryaev2001} the conditional law of $\mu_t$
given $\F_t$ and $\kappa=k$ is $N(m_t^k,v_t)$ and $Y-c\int m^k$ is a
Brownian motion under $\Pp(\cdot\mid\kappa=k)$. Since $m^k$ is a
Lipschitz nonanticipative functional of $Y$, the law of $Y$ on $[0,t]$
under $\Pp(\cdot\mid\kappa=k)$ has density $\Lambda_t^k$ with respect to
Wiener measure \citep[Chapter~7]{liptsershiryaev2001}. Bayes' formula
gives $\Pp(\kappa=k\mid\F_t)=w_t^k$, and summing over $k$ gives the
density. The innovation process of an observation with
square-integrable drift is a Brownian motion
\citep{fujisakikallianpurkunita1972}, and $\E[\mu_t\mid\F_t]=m_t$.

(iii) With $D=\sum_jp_j\Lambda^j$ one has
$d\Lambda^k=\Lambda^kcm^k\,dY$ and $dD=Dcm\,dY$, and It\^o's formula
for the quotient gives $dw^k=w^kc(m^k-m)(dY-cm\,dt)$. In terms of
$\bar B$, $dm^k=[(-am^k+\beta_k)+c^2v(m-m^k)]dt+cv\,d\bar B$. Write
$\varphi=\varphi_{v_t}(x-m_t^k)$ and let primes denote derivatives in
$x$. Then $\partial_m\varphi=-\varphi'$,
$\partial_m^2\varphi=\varphi''$,
$\partial_v\varphi=\tfrac12\varphi''$, and It\^o's formula gives the
diffusion coefficient
$\varphi w^kc(m^k-m)+w^kcv\,\partial_m\varphi=q^kc(x-m)$, because
$v\,\partial_m\varphi=(x-m^k)\varphi$, and the drift
\begin{multline*}
 w^k\partial_m\varphi\,[(-am^k+\beta_k)+c^2v(m-m^k)]
 +w^k\partial_m\varphi\,c^2v(m^k-m)
 +\tfrac12w^k\varphi''(\dot v+c^2v^2)\\
 =w^k\big[(am^k-\beta_k)\varphi'+\tfrac12(S-2av)\varphi''\big].
\end{multline*}
Since $v\varphi''=(x-m^k)^2\varphi/v-\varphi$ and
$(m^k-x)\varphi'=(x-m^k)^2\varphi/v$, one has
$am^k\varphi'-av\varphi''=ax\varphi'+a\varphi=(ax\varphi)'$, and the
drift equals $L_k^*q^k$.

(iv) Integration by parts in the linear equation for $m^k$ gives
$\sup_{t\le T}|m_t^k|\le C(1+\sup_{t\le T}|Y_t|)$ with a deterministic
$C$, and $\sup_{t\le T}|Y_t|$ has all moments because, given $\kappa$,
$(\mu,Y)$ is a Gaussian process with continuous paths.
\end{proof}

\begin{theorem}[Gaussian mixture prior]\label{fr:thm:mix}
Let $\beta_k=0$ for all $k$, so that the state is the Markov process
$d\mu=-a\mu\,dt+\sqrt S\,dW$ with initial law
$\sum_kp_kN(m_0^k,v_0)$, and let the $m_0^k$ be distinct. Then the
filter $f_t=\sum_kw_t^k\varphi_{v_t}(\cdot-m_t^k)$ satisfies the
regular filter assumption on every finite horizon, with $b(x)=-ax$,
diffusion coefficient $S$ and no jumps. The entropy balance holds with
$P_t=-a+\tfrac S2J_t$, and $M$ is a martingale. Moreover
\[
 m_t^k-m_t^j=(m_0^k-m_0^j)\exp\Big(-\int_0^t(a+c^2v_s)\,ds\Big)\ne0,
\]
so $f_t$ is not Gaussian at any time, $J_t>1/V_t$, and $P_t>P_t^-$
when $S>0$. Also $2I_t=c^2V_t$, so the stopped scalar noise floor
applies with $\kappa=c^2$ when $a\ge0$.
\end{theorem}
\begin{proof}
Summing Proposition~\ref{fr:prop:mix}(iii) over $k$ gives (S2) with
$L^*=L_k^*$. (S1) holds with
$\Gamma_t=\sum_kw_t^k\delta_{m_t^k}$; (S3) holds with
$\bar G_t=\sup_{s\le t}\max_k|m_s^k|^2$ by
Proposition~\ref{fr:prop:mix}(iv); (S4) is immediate.
Lemma~\ref{fr:lem:verify} and Corollary~\ref{fr:cor:exp} apply. The
difference $m^k-m^j$ solves
$\dot\Delta=-(a+c^2v)\Delta$. The weights are positive, and a
Gaussian convolution of a measure with at least two atoms and finite
support is not Gaussian: its characteristic function is
$e^{-vz^2/2}\hat\Gamma(z)$ and $|\hat\Gamma|$ does not tend to zero,
so equality with $e^{imz-Vz^2/2}$ forces $V=v$ and $\Gamma=\delta_m$.
The equality case of the entropy balance theorem gives $J_t>1/V_t$.
\end{proof}

\begin{theorem}[Bene\v{s} filter]\label{fr:thm:benes}
Let $dX_t=\tanh(X_t)\,dt+dW_t$ as in \citet{benes1981}, let $X_0$ have
density proportional to $\cosh(x)\varphi_{v_0}(x-m_0)$ with $v_0>0$,
and let $dY_t=cX_t\,dt+dB_t$ with $B$ independent of $(X_0,W)$. Let
$\dot v=1-c^2v^2$, $v(0)=v_0$, and
$d\theta_t=cv_t(dY_t-c\theta_t\,dt)$, $\theta_0=m_0$. Then
\[
 f_t(x)=\frac{\cosh(x)}{\cosh(\theta_t)}\,e^{-v_t/2}\,\varphi_{v_t}(x-\theta_t)
\]
is the conditional density of $X_t$ given $\F_t$, it satisfies the
regular filter assumption on every finite horizon with
$b(x)=\tanh x$ and diffusion coefficient $1$, the entropy balance
holds with $P_t=\pi_t(\operatorname{sech}^2)+\tfrac12J_t$, $M$ is a
martingale, and $f_t$ is not Gaussian at any time.
\end{theorem}
\begin{proof}
Take the mixture model above with $K=2$, labels $\pm$, $a=0$,
$S=1$, $\beta_\pm=\pm1$, $m_0^\pm=m_0\pm v_0$ and
$p_\pm=e^{\pm m_0}/(2\cosh m_0)$, and put $X=\mu$.

\emph{Equivalence in law.} Under
$\Pp(\cdot\mid\kappa=\pm)$ the path $X$ on $[0,t]$ has, with respect
to the law of a Brownian motion started from $N(m_0,v_0)$, the density
$[\varphi_{v_0}(X_0-m_0\mp v_0)/\varphi_{v_0}(X_0-m_0)]
\exp\{\pm(X_t-X_0)-t/2\}=e^{\pm X_t}e^{\mp m_0-v_0/2-t/2}$. By Bayes'
formula $\Pp(\kappa=\pm\mid\F_t^X)=e^{\pm X_t}/(2\cosh X_t)$, so
$\E[\beta_\kappa\mid\F_t^X]=\tanh X_t$, and
$X_t-X_0-\int_0^t\tanh X_s\,ds$ is a continuous martingale of the
filtration of $X$ with quadratic variation $t$, hence a Brownian
motion. Evaluating at $t=0$ shows that $X_0$ has density
proportional to $\cosh(x)\varphi_{v_0}(x-m_0)$. Thus $X$ is a weak
solution of the Bene\v{s} equation with the stated initial law. The
drift is Lipschitz, so the law of $X$ is unique, and $B$ is
independent of $X$ in both models. The joint law of $(X,Y)$, and with
it the conditional density as a functional of $Y$, is the same.

\emph{Invariants.} The difference $\Delta=m^+-m^-$ solves
$\dot\Delta=2-c^2v\Delta$, as does $2v$, with the same initial value,
so $m^+-m^-=2v$. Then $d\log(w^+/w^-)=c\Delta\,dY
-\tfrac12c^2\Delta(m^++m^-)\,dt$ and
$d(m^++m^-)=2cv\,dY-c^2v(m^++m^-)\,dt$ coincide, with the same
initial value $2m_0$. With $\theta=\tfrac12(m^++m^-)$ this gives
$m^\pm=\theta\pm v$, $w^\pm=e^{\pm\theta}/(2\cosh\theta)$, the stated
equation for $\theta$, the stated form of $f$, and
\[
 \frac{q_t^+(x)}{q_t^-(x)}=e^{2x},\qquad
 q_t^+-q_t^-=\tanh(x)\,f_t .
\]
\emph{Regularity.} Summing Proposition~\ref{fr:prop:mix}(iii) over the
two labels, the drift is
$\tfrac12f''-(q^+-q^-)'=\tfrac12f''-(\tanh f)'$, which is (S2) with
$a=0$ and $b_0=\tanh$. (S1), (S3) and (S4) hold as in
Theorem~\ref{fr:thm:mix}, and $m^+-m^-=2v_t>0$ excludes a Gaussian.
\end{proof}

\paragraph{Compound Poisson jumps.}
Let $a\in\R$, $S\ge0$, $c\ne0$, $\lambda>0$, and let $\nu$ be a
probability measure on $\R$ with $\int y^2\nu(dy)<\infty$. Let
\[
 d\mu_t=-a\mu_t\,dt+\sqrt S\,dW_t+dL_t,\qquad
 \mu_0\sim N(m_0,v_0),\ v_0>0,\qquad dY_t=c\mu_t\,dt+dB_t,
\]
where $L_t=\sum_{i\le N_t}\zeta_i$ is compound Poisson with rate $\lambda$
and jump law $\nu$, and $\mu_0$, $W$, $B$, $L$ are independent. Let
$v$ solve $\dot v=S-2av-c^2v^2$, $v(0)=v_0$, and put
\[
 dm_t^0=-am_t^0\,dt+cv_t(dY_t-cm_t^0\,dt),\quad m_0^0=m_0,\qquad
 \eta_t=\sum_{i\le N_t}\Psi(t,T_i)\zeta_i,\quad
 \Psi(t,s)=e^{-\int_s^t(a+c^2v_r)\,dr},
\]
with $T_i$ the jump times, so that
$d\eta=-(a+c^2v)\eta\,dt+dL$.

\begin{theorem}[jumps with a Gaussian factor]\label{fr:thm:jump}
On every finite horizon $[0,T]$:
\begin{enumerate}
\item[(i)] the conditional law of $\mu_t$ given $\F_t$ and the path of
 $L$ is $N(m_t^0+\eta_t,v_t)$, and the conditional density given
 $\F_t$ is $f_t=\Gamma_t*\varphi_{v_t}$, where $\Gamma_t$ is the
 conditional law of $m_t^0+\eta_t$ given $\F_t$;
\item[(ii)] $f$ satisfies the regular filter assumption with forward
 operator $(axf)'+\tfrac S2f''+\lambda(\nu*f-f)$;
\item[(iii)] the entropy balance holds with
 $P_t=-a+\tfrac S2J_t+K_t$,
 $K_t=\lambda\int D(f_t\Vert f_t(\cdot+y))\,\nu(dy)
 =-\lambda\int(\nu*f_t-f_t)\log f_t$, $M$ is a martingale,
 $\E\int_0^TK_t\,dt<\infty$, and
 \[
  \E H_t-\E H_0=\int_0^t\big(-a+\tfrac S2\E J_r+\E K_r
  -\tfrac{c^2}2\E V_r\big)dr .
 \]
\end{enumerate}
The jump law needs neither a density nor a moment beyond the second,
and $S=0$ is allowed.
\end{theorem}
\begin{proof}
\emph{Step 1: conditionally Gaussian structure.} Let
$d\bar L=-a\bar L\,dt+dL$, $\bar L_0=0$. Then
$\tilde\mu=\mu-\bar L$ is a Gaussian Ornstein--Uhlenbeck process
independent of $L$, observed through
$\tilde Y=Y-c\int\bar L$, and $\F_t\vee\sigma(L)$ is generated by
$\tilde Y$ up to $t$ and $L$. By independence and the Kalman--Bucy
theorem the conditional law of $\tilde\mu_t$ given $\F_t\vee\sigma(L)$
is $N(\tilde m_t,v_t)$ with
$d\tilde m=-a\tilde m\,dt+cv(d\tilde Y-c\tilde m\,dt)$. Hence
$m^L=\tilde m+\bar L$ solves
$dm^L=-am^L\,dt+dL+cv(dY-cm^L\,dt)$, the difference $m^L-m^0$ solves
the equation of $\eta$, and $m^L=m^0+\eta$. Let
$(\G_t)$ be the usual augmentation of $\sigma(Y_s,L_s:s\le t)$, which
contains $\F_t$. By independence of $(\tilde\mu,\tilde Y)$ and $L$ and
backward martingale convergence as $\epsilon\downarrow0$ on
$\sigma(\tilde Y_s,L_s:s\le t+\epsilon)$, $N(m_t^L,v_t)$ is also the
conditional law of $\mu_t$ given $\G_t$. Explicitly, write
$(\F^{\tilde Y}_s)$ for the augmented filtration of $\tilde Y$, which is
that of the Gaussian innovation Brownian motion and hence right
continuous. For bounded continuous $g$ and $\epsilon>0$, independence
gives
$\E[g(\tilde\mu_t)\mid\F^{\tilde Y}_{t+\epsilon}\vee\sigma(L)]
=\E[g(\tilde\mu_t)\mid\F^{\tilde Y}_{t+\epsilon}]$, which converges in
$L^1$ to
$\E[g(\tilde\mu_t)\mid\F^{\tilde Y}_t]=\int g\,dN(\tilde m_t,v_t)$.
Since $\G_t\subseteq\F^{\tilde Y}_{t+\epsilon}\vee\sigma(L)$ for every
$\epsilon>0$ and $\tilde m_t$, $\bar L_t$ are $\G_t$-measurable, the
tower property gives the claim. Moreover
$\hat B_t=Y_t-c\int_0^tm_s^L\,ds$ is a continuous
$(\G_t)$ martingale with quadratic variation $t$: for $s<t$,
$\E[\hat B_t-\hat B_s\mid\G_s]
=\E[\int_s^tc(\mu_r-m_r^L)\,dr\mid\G_s]=0$, because
$\E[\mu_r\mid\G_r]=m_r^L$ and $B$ is a Brownian motion of the augmented
filtration of $(\mu_0,W,B,L)$, which contains $(\G_t)$. So $\hat B$ is a
$(\G_t)$ Brownian motion, and $L$ has the same compensator
$\lambda\nu(dy)\,dt$ with respect to $(\G_t)$.

\emph{Step 2: a version of the density.} The process $\eta$ is
c\`adl\`ag and $(\F_t)$ is right continuous, so the conditional law of
$\eta_t$ given $\F_t$ has a version $\Xi_t$ that is a c\`adl\`ag
process with values in the probability measures on $\R$ with the weak
topology \citep[Chapter~2, Corollary~2.26]{baincrisan2009}. Let
$\Gamma_t$ be the image of $\Xi_t$ under $\eta\mapsto m_t^0+\eta$ and
$f_t=\Gamma_t*\varphi_{v_t}$. By Step~1 and the tower property $f_t$
is a version of the conditional density of $\mu_t$ given $\F_t$, and
$f_t(x)=\E[\varphi_{v_t}(x-m_t^L)\mid\F_t]$ almost surely for each
$(t,x)$. For fixed $x$ the path $t\mapsto f_t(x)$ is c\`adl\`ag,
because $\varphi_{v_t}(x-m_t^0-\eta)$ is bounded, continuous in
$\eta$ and continuous in $t$ uniformly in $\eta$; the uniformity holds
because $(v,z)\mapsto\varphi_v(z)$ is uniformly continuous on
$[v_-,v_+]\times\R$ and $t\mapsto(v_t,m_t^0)$ is continuous.

\emph{Step 3: the filtering equation at each point.} Fix $x$ and put
$\Phi_t=\varphi_{v_t}(x-m_t^L)$. In the filtration $(\G_t)$ the
observation is $dY=cm^L\,dt+d\hat B$ and
$dm^L=-am^L\,dt+cv\,d\hat B+dL$. It\^o's formula, with the continuous
part computed as in Proposition~\ref{fr:prop:mix}(iii) for a single
component and with $\varphi_v(x-m-y)-\varphi_v(x-m)$ for a jump of
size $y$, gives
\[
 \Phi_t=\Phi_0+\int_0^tA_s\,ds+\int_0^tc(x-m_s^L)\Phi_s\,d\hat B_s
 +N_t^d,\qquad
 A_s=\big[(ax\varphi)'+\tfrac S2\varphi''
 +\lambda(\nu*\varphi-\varphi)\big](x),
\]
where $\varphi=\varphi_{v_s}(\cdot-m_s^L)$ and $N^d$ is the
compensated sum of jumps, a purely discontinuous $(\G_t)$ martingale.
The processes $\Phi$, $A$ and the integrands are bounded for fixed
$x$, and $\E\int_0^T(cm_s^L)^2ds<\infty$. The general filtering
theorem for a semimartingale observed in additive white noise
\citep[Theorem~8.1]{liptsershiryaev2001}, see also
\citet{fujisakikallianpurkunita1972}, applied in $(\G_t)$
with observation noise $\hat B$, gives
\begin{multline*}
 \E[\Phi_t\mid\F_t]=\E[\Phi_0\mid\F_0]+\int_0^t\E[A_s\mid\F_s]\,ds\\
 +\int_0^t\big(\E[c(x-m_s^L)\Phi_s\mid\F_s]
 +\E[cm_s^L\Phi_s\mid\F_s]-cm_s\E[\Phi_s\mid\F_s]\big)\,d\bar B_s,
\end{multline*}
where the first term of the integrand is the conditional mean of the
density of the bracket of $\Phi$ with $\hat B$, the innovation process
is $\bar B=Y-c\int m$ with $m_s=\E[m_s^L\mid\F_s]$, and $\bar B$ is an
$(\F_t)$ Brownian motion. The integrand simplifies to
$c(x-m_s)f_s(x)=f_s(x)u_s(x)$. Differentiation under the integral with
respect to $\Gamma_s$ gives $\E[A_s\mid\F_s]=L^*f_s(x)$. The right side
is continuous in $t$ and $f_t(x)$ is c\`adl\`ag, so the two sides are
indistinguishable and $t\mapsto f_t(x)$ is continuous. This holds
simultaneously for rational $x$. Since $|f_t'|\le C$ uniformly in $t$
by Lemma~\ref{fr:lem:conv}(a), continuity in $t$ extends to every $x$.
The field $f_t(x)-f_0(x)-\int_0^tL^*f_s(x)\,ds$ is continuous in
$(t,x)$, because $|L^*f_s(x)|\le C(1+|x|)$ and $L^*f_s$ is continuous
in $x$, and for each $x$ it is a version of
$\int_0^tf_s(x)u_s(x)\,d\bar B_s$. This establishes (S2).

\emph{Step 4: moments.} $|\eta_t|\le e^{|a|T}\sum_{i\le N_T}|\zeta_i|$,
and the right side is square integrable. Let $Z_t$ be a c\`adl\`ag
version of the martingale
$\E[\sup_{s\le T}\eta_s^2\mid\F_t]$. For each integer $k$ the
c\`adl\`ag processes $\Xi_t(\eta^2\wedge k)$ and $Z_t$ satisfy
$\Xi_t(\eta^2\wedge k)\le Z_t$ almost surely at each $t$, hence for
all $t$ at once, and letting $k$ increase gives
$\Xi_t(\eta^2)\le Z_t$ for all $t\le T$. Therefore
\[
 G_t=\int m^2\,\Gamma_t(dm)\le\bar G_t:=
 2\sup_{s\le t}(m_s^0)^2+2Z_t .
\]
As in Proposition~\ref{fr:prop:mix}(iv),
$\sup_{t\le T}|m_t^0|\le C(1+\sup_{t\le T}|Y_t|)$, which is square
integrable since $\E\sup_{t\le T}\mu_t^2<\infty$. Optional stopping
gives $\E Z_\sigma=\E Z_0$. This establishes (S3), and (S4) is
immediate. (S1) holds by Proposition~\ref{fr:prop:mix}(i) and Step~2.
Lemma~\ref{fr:lem:verify} and Corollary~\ref{fr:cor:exp} give (ii) and
(iii). The two forms of $K$ agree because
$\int(\nu*f)\log f=\int\!\!\int f(x)\log f(x+y)\,dx\,\nu(dy)$.
\end{proof}

\begin{remark}[implications for Chapter~\ref{ch:jumps-marks}]\label{fr:rem:jumps}
The argument extends without change from one observation channel to
several linear channels with constant loadings $c_1,\dots,c_k$
(replacing $c^2$ by $\sum_ic_i^2$ and $c\,dY$ by $\sum_ic_i\,dY^i$).
This covers the public record $dD=\sqrt\rho\,\mu\,dt+dB$ together with
any flow adapted to the public history whenever the histories of
$(D,Q)$ and of $(D,B^z)$ coincide, as well as a linear flow
$x=T(\mu-p)$ with constant $T$ and public $p$ whenever the histories
of $(D,Q)$ and of $(D,Q+T\int p)$ coincide. For these channels and a
Gaussian initial law with positive variance:
\begin{itemize}
\item the filter-regularity hypothesis of
 Theorem~\ref{jn:thm:epi} holds, and the jump contribution to the
 entropy rate is $\E K_t$;
\item the filter-regularity hypothesis invoked in
 Theorem~\ref{jn:thm:sharp}(ii), which has a Gaussian initial state, a
 single record channel and an uninformative flow, is discharged;
\item the filter-regularity hypothesis of the pure-jump corollary
 ($S=0$, that is $\Sigma=0$ in Chapter~\ref{ch:jumps-marks}) holds:
 $v_t>0$ on every finite horizon even though
 $v_t\to0$ as $t\to\infty$ when $a\ge0$, because the constants of
 Lemma~\ref{fr:lem:verify} are finite on each fixed horizon $[0,T]$
 and the balance of Corollary~\ref{fr:cor:exp} holds at every finite
 $t$.
\end{itemize}
In Theorem~\ref{jn:thm:genie}, conditioning on the path of $L$ also
yields a Gaussian filter by Step~1 when the flow is linear as above.
\end{remark}

\begin{remark}[remaining boundary]\label{fr:rem:scope}
The proofs above rely on three properties: linear observations with
constant loadings, linear state dynamics conditional on a discrete or
jump component, and a Gaussian factor in the initial law. Any initial
law of the form $\Gamma_0*N(0,v_0)$ with $v_0>0$ and finite second
moment is covered by the same proof on replacing $\eta_t$ by
$\eta_t+\Psi(t,0)\xi$ for an independent $\xi\sim\Gamma_0$;
Theorem~\ref{fr:thm:mix} is the finitely supported jump-free case.
In $\R^d$ the scalar variance $v_t$ becomes the solution of the matrix
Riccati equation and Lemma~\ref{fr:lem:conv} holds with $v_-,v_+$
equal to its extreme eigenvalues. For a scalar state with $S>0$ and without jumps,
Appendix~\ref{app:filter_reg} proves the regular filter assumption for
bounded nonlinear order flow $h_t(\mu_t)$ with bounded derivatives,
including bounded public history-dependent loadings of bounded response
shapes and a continuous public feedback variable
(Theorems~\ref{fr1:T:reg} and~\ref{fr1:T:bal}); the filter is then not
a Gaussian convolution, and the proof is by a gauge transformation and
Gaussian envelopes. For a scalar linear state with $S\ge0$ and
without jumps, the same appendix proves the regular filter assumption
for the linear response $\mathsf T_t(\mu_t-p_t)$ with a
history-dependent, possibly unbounded loading and an initial law
$\Gamma_0*N(0,v_0)$, $v_0>0$, with $\Gamma_0$ of Gaussian tails
(Theorems~\ref{lf:T:rep}, \ref{lf:T:reg} and~\ref{lf:T:exp}); the
filter is a Gaussian convolution whose variance solves the Riccati
equation driven by the squared loading along the observed path, and no
hypothesis that two observation histories coincide is needed. What
remains an assumption is filter regularity for channels that are the
sum of a linear and a bounded nonlinear part, for history-dependent
loadings combined with jumps or with a mixing law $\Gamma_0$ that has
only a finite second moment, for nonlinear channels combined with
jumps or with $S=0$, for infinite-activity jump processes, and for
initial laws with atoms when $S=0$ (where $f_t$ need not admit a
density).
\end{remark}
\endgroup

\section{Intermittent trading and duty-cycle fragility}\label{sec:duty-cycle}
The model of this section and the next is a desk that receives its
signal with a delay and trades in bursts, the stylised form of an
automated strategy that is switched on and off (welfare and fragility
consequences of correlated algorithmic rules are studied in general
decision settings by \citealp{kleinbergraghavan2021}). Nothing in the
mathematics is specific to automation: the results are statements
about duty cycles in a reduced form of the capacity model of
Chapter~\ref{sec:cap}, and
the objective is the reduced one stated in the assumption below.
\paragraph{Definition (effective innovations).}
Let the fundamental follow a centered stationary Gaussian Ornstein--Uhlenbeck process with
reversion $a>0$ and variance rate $\Sigma>0$. Suppose the estimate
from the undelayed signal has stationary residual variance $V_n$
and OU innovations of variance rate $\Sigma-2aV_n>0$.
With delay $\Delta\ge0$ the predictable estimate is the old estimate
multiplied by $e^{-a\Delta}$. The OU innovation over the delay is
independent of the old record and error by assumption, with variance
$\Sigma\int_0^\Delta e^{-2at}dt$. Thus
\[
 V_{\rm noise}=e^{-2a\Delta}V_n+
 \frac{\Sigma}{2a}(1-e^{-2a\Delta}),\qquad
 S=\Sigma-2aV_{\rm noise}=e^{-2a\Delta}(\Sigma-2aV_n).
\]
For a signal equal to the fundamental plus independent stationary
centered Gaussian OU noise of the same reversion and variance rate
$\rho r_\eta\Sigma$, $\rho r_\eta\ge0$, projecting on the signal
history gives $V_n=\Sigma\rho r_\eta/[2a(1+\rho r_\eta)]$.
Indeed, write $r=\rho r_\eta$, $Y=\mu+\eta$. At lag $t\ge0$
both $\operatorname{Cov}(\mu_0,Y_{-t})$ and $\operatorname{Cov}(Y_0/(1+r),Y_{-t})$ equal
$\Sigma e^{-at}/(2a)$. Joint Gaussianity makes the residual independent
of each finite signal history and hence of the generated filtration.
Its variance is $\Sigma[1-1/(1+r)]/(2a)$.
\paragraph{Assumption (active phase).}
In the reduced market the centered Gaussian error has variance $v>0$, the order
rate is $x=\beta e$, $\beta\ge0$, and independent flow noise has
volatility $\sigma_z>0$. The variance satisfies
\[
 \dot v=S-2av-\beta^2v^2/\sigma_z^2 .
\]
Capacity is adjustable at each realized rate. For $k>0$ the infimum
of $x^2/(2T)+kT$ over $T>0$ is $\sqrt{2k}|x|$.
Write $\alpha=2\sqrt{k/\pi}$, $c=\sigma_z\sqrt S$ and
$\chi=2a\alpha^2/S$. At constant variance $v=\alpha^2s^2$, $s>0$,
expected net revenue per active unit of time is
\[
 \Pi(s)=\beta v-\alpha\beta\sqrt v
       =c\sqrt{1-\chi s^2}(1-1/s).
\]
For a required revenue rate $C>0$ choose a duty fraction $0<p\le1$
and $s$ to minimize the active contribution $pv$ subject to
$p\Pi(s)\ge C$. Silent errors and reset costs are excluded from this objective.
\paragraph{Remark (reduced dynamics).}
The variance equation and gross revenue $E(xe)$ are model inputs.
Subtracting $\sqrt{2k}|x|$ from the cost leaves
$(|x|-\sqrt{2k}T)^2/(2T)$, minimized at zero residual for $x\ne0$
and tending to zero as $T\downarrow0$ for $x=0$. Integration of the normal density gives
$E|e|=2\sqrt{v/(2\pi)}\int_0^\infty t e^{-t^2/2}dt=\sqrt{2v/\pi}$.
Stationarity gives $\beta v=\sigma_z\sqrt{S-2av}$, proving the formula.
\paragraph{Theorem (finite-cost optimum).}
Positive revenue requires $\chi<1$ and $1<s<\chi^{-1/2}$. For $0<\chi<1$ let $s_*$ solve
\[
 g(s)=\chi s^3-2\chi s^2-2s+3=0,\qquad
 1<s_*<\min(3/2,\chi^{-1/2}).
\]
This solution is unique. Set
\[
 C_*=\Pi(s_*),\qquad C_{\max}=c(1-\chi^{1/3})^{3/2}.
\]
For $0<C<C_*$ the optimum is $(s_*,C/C_*)$ in $(s,p)$ coordinates.
For $C_*\le C\le C_{\max}$ it is continuous activity at the smaller
solution of $\Pi(s)=C$, with coincident roots at the maximum. Larger costs are infeasible.
\paragraph{Proof.}
Reality requires $\chi s^2\le1$ and positive revenue requires
strict inequality and $s>1$. At fixed feasible $s$ the least duty
is $C/\Pi(s)$. Up to the positive factor $C\alpha^2/c$
the objective becomes $s^3/[(s-1)\sqrt{1-\chi s^2}]$, with logarithmic
derivative $3/s-1/(s-1)+\chi s/(1-\chi s^2) =-g(s)/[s(s-1)(1-\chi s^2)]$.
One has $g(1)=1-\chi$, $g(3/2)=-9\chi/8$ and $g(\chi^{-1/2})=1-\chi^{-1/2}$.
On $[1,3/2]$, $3s^2-4s\le3/4$, so $g'\le-5/4$.
Thus there is exactly one root before the smaller endpoint. Beyond $3/2$ in the domain,
$g<0$ since $\chi s^2(s-2)\le0$ up to $2$ and is less than $s-2$ thereafter. Since
$\Pi'=c(1-\chi s^3)/(s^2\sqrt{1-\chi s^2})$ and revenue vanishes
at both endpoints, its maximum is $\Pi(\chi^{-1/3})=C_{\max}$.
There the objective has logarithmic derivative $2/s>0$, whence
$s_*<\chi^{-1/3}$. The feasible interval between the two revenue
roots contains $s_*$ exactly for $C\le C_*$. Otherwise the objective
increases throughout that interval, selecting its left endpoint. \hfill$\square$
\paragraph{Corollary (variance and kurtosis).}
Let $X=BG$ for an independent Bernoulli clock of mean $p$ and a
centered active shock of variance $v$ and standardized fourth moment
$\kappa_G$. Since $B^j=B$ for integers $j\ge1$,
\[
 E X^2=pv,\qquad \kappa_X=\frac{E X^4}{(E X^2)^2}
 =\frac{\kappa_G}{p},\qquad E X^2\,\kappa_X=\kappa_G v .
\]
\paragraph{Proof.}
Independence gives $EX^4=p\kappa_Gv^2$ and $EX^2=pv$.
For standard normal $Z$ with density $\phi$, integration by parts
using $\phi'=-z\phi$ gives $EZ^4=3EZ^2=3$ since $z^3\phi(z)\to0$
at either tail. Thus in the intermittent Gaussian optimum the product is
$12ks_*^2/\pi$. Implicit differentiation gives $ds_*/d\chi<0$
since $g_s<0$ and $g_\chi=s_*^2(s_*-2)<0$.
The product decreases from $27k/\pi$ to $12k/\pi$ as $\chi$
ranges from zero to one along intermittent solutions, that is, for
$C<C_*(\chi)$; this condition tightens as $\chi\uparrow1$, because
$s_*\to1$ and $C_*(\chi)=\Pi(s_*)\to0$.
At $\chi=0,1$ the limiting roots in $[1,3/2]$ are respectively
$3/2,1$ by strict decrease there. At these points
$(g_s,g_\chi)=(-2,-9/8),(-3,-1)$ respectively. The implicit
derivative $-g_\chi/g_s$ and smoothness give $s_*=3/2-9\chi/16+O(\chi^2)$ and
$s_*=1+(1-\chi)/3+O((1-\chi)^2)$ at the respective endpoints. \hfill$\square$

\section{Silent errors, resets and aggregation}
\paragraph{Proposition (silent OU segment).}
Let the silent interval have length $h>0$, initial variance $l\ge0$
and $\beta=0$. Define $\mathcal A(x)=\int_0^1e^{-xt}\,dt$,
$v_\infty=S/(2a)$, $d=l-v_\infty$ and $x=2ah$.
At a uniform silent time the random variance $V$ satisfies
\[
 m=EV=v_\infty+d\mathcal A(x),\qquad
 EV^2=m^2+d^2[\mathcal A(2x)-\mathcal A(x)^2].
\]
For centered Gaussian errors conditional on phase and variance,
with active variance $v$ and active fraction $p$, error kurtosis is
\[
 \kappa_e=3\frac{pv^2+(1-p)EV^2}{(pv+(1-p)m)^2}.
\]
\paragraph{Proof.}
Solve the silent variance equation to get $V=v_\infty+d e^{-xU}$
for uniform $U$ on $[0,1]$. Integrate the first two powers and use
the conditional Gaussian fourth moment. For fixed $m>0$ and fixed
phase laws the limit as $p\downarrow0$ is $3EV^2/m^2$.
For $l=0$ this limit tends to four as $h\downarrow0$ because
$V/(Sh)=(1-e^{-xU})/x=U+O(x)$ uniformly, so the ratio tends to
$3(1/3)/(1/2)^2=4$. If $m=o(pv)$ and $EV^2=o(pv^2)$,
the numerator is $3pv^2(1+o(1))$ and denominator $p^2v^2(1+o(1))$. \hfill$\square$
\paragraph{Proposition (continuous periodic path).}
Suppose a silent arc rises from $l>0$ to $u$ and a continuous
active arc returns to $l$ without exceeding $u$. Let $m$ be the mean
variance over the silent arc and $p$ the active fraction of the cycle.
If total net revenue is positive, then
\[
 m\ge(l+u)/2>2k/\pi,\qquad
 \text{cycle mean variance}\ \ge(1-p)m .
\]
\paragraph{Proof.}
The active integrand $\beta\sqrt v(\sqrt v-\alpha)$ forces
$u>\alpha^2$. The rising silent path is concave since
$\ddot v=-2a\dot v\le0$, hence lies above its chord.
Integrating $l+(u-l)t/h$ over the silent interval and dividing by
$h$ gives $(l+u)/2>u/2>2k/\pi$. Active variance is nonnegative.
For constant $\beta$ the right side is locally Lipschitz in $v$,
so a trajectory reaching a zero of the drift would be constant
by uniqueness. A returning arc must therefore decrease throughout. \hfill$\square$
\paragraph{Proposition (short reset).}
On a decreasing pulse from fixed $u$ to $l$, $0<l<u$, of duration
$\epsilon$, put $D_\epsilon=\int E x_t^2\,dt$ over the pulse. Then
\[
 D_\epsilon=\sigma_z^2\left[\log(u/l)+
       \int_0^\epsilon(S/v_t-2a)\,dt\right].
\]
Fixed capacity costs tend to $\sigma_z^2\log(u/l)/(2T)$.
Optimal pulse-constant capacity costs $\sqrt{2k\epsilon D_\epsilon}$, which tends to zero.
\paragraph{Proof.}
Use $E x_t^2=\beta_t^2v_t$ and integrate $E x_t^2/\sigma_z^2=S/v_t-2a-(\log v_t)'$.
The integral in brackets has modulus at most $(S/l+2a)\epsilon$.
The cost $D_\epsilon/(2T)+kT\epsilon$ is minimized at
$T=\sqrt{D_\epsilon/(2k\epsilon)}$ by the square identity above
for sufficiently small $\epsilon$ since the limiting energy is positive.
Fully adjustable capacity can choose this constant as well.
These limits concern fixed endpoints and a single pulse. \hfill$\square$
\paragraph{Theorem (fixed reset fee in the linear ramp model).}
Assume a silent ramp of variance $St$ from zero, a constant active
variance $v>0$, active revenue $\Pi>C>0$ and one fee $R>0$ per
cycle of length $L$. Put $r=R/\Pi$ and $b=1-C/\Pi$. At break-even $p=1-b+r/L$ and $L\ge r/b$.
The unique minimum of $V(L)=vp+S(1-p)^2L/2$ occurs at
\[
 L_*=\frac{\sqrt{r^2+2vr/S}}{b},\qquad
 V(L_*)=v(1-b)+Sb(\sqrt{r^2+2vr/S}-r)<v .
\]
\paragraph{Proof.}
Break-even means $p\Pi L=CL+R$, with $p\le1$ exactly for $L\ge r/b$.
Integrating $St$ up to $(1-p)L$ and dividing by $L$ yields the
silent term. Substitution gives $v(1-b)-Sbr+Sb^2L/2+(vr+Sr^2/2)/L$.
Its derivative is $Sb^2/2-(vr+Sr^2/2)/L^2$, strictly increasing
with unique zero $L_*>r/b$. At that zero the two variable terms
are equal and sum to $Sb\sqrt{r^2+2vr/S}$. Strict decrease from
$V(r/b)=v$ gives the strict bound. With $v,\Pi,S,R$ fixed,
$p_*$ tends to $r/\sqrt{r^2+2vr/S}>0$ as $C\downarrow0$.
If $R=o(C^2)$, $L_*\asymp\sqrt r$ and $r/L_*\asymp\sqrt r$,
so extra duty and silent cost in variance units are $o(C)$. \hfill$\square$
\paragraph{Remark (ramp boundary).}
This calculation assumes zero reversion on the silent ramp and
instantaneous phase changes with the specified fee.
\paragraph{Theorem (correlated desk clocks).}
Let $S_N=\sum_{i=1}^N B_iG_i$, where the $G_i$ are independent
copies of $G$ independent of the entire clock vector.
The Bernoulli clocks have common mean $0<p<1$ and pairwise
correlation $\rho_c\in[0,1]$. Write $\kappa_{\rm ex}=\kappa-3$ for excess kurtosis. Then
\[
 \kappa_{\rm ex}(S_N)=\frac{\kappa_G/p-3}{N}
 +3(1-1/N)\rho_c\frac{1-p}{p}.
\]
For independent centered Gaussian noise $\eta$ of variance $n$,
\[
 \kappa_{\rm ex}(S_N+\eta)
 =\left(\frac{Npv}{Npv+n}\right)^2\kappa_{\rm ex}(S_N).
\]
\paragraph{Proof.}
Only fourth powers and pairs of squares survive centering and
independence. Each unordered pair has six arrangements and
$E B_iB_j=p^2+\rho_cp(1-p)$ by the correlation definition. Thus $E S_N^2=Npv$ and
\[
 E S_N^4=Np\kappa_Gv^2+
 3N(N-1)[p^2+\rho_cp(1-p)]v^2 .
\]
Divide by $(Npv)^2$ and subtract three. For $A=Npv$,
$E(S_N+\eta)^4=E S_N^4+6An+3n^2$ by independence. Subtracting
$3(A+n)^2$ leaves $E S_N^4-3A^2$, proving attenuation.
For $S_N/N+\eta$ replace $n$ by $N^2n$ in the attenuation factor.
If all desks share one $G$, the raw kurtosis instead equals
$\kappa_G E K^4/(E K^2)^2$ for $K=\sum_i B_i$, requiring higher
joint clock moments in general. \hfill$\square$
\paragraph{Corollary (order of limits).}
For fixed $v,\kappa_G$, $p\asymp C$, $N\asymp C^{-\xi}$,
$\xi>0$, and $\rho_c\asymp C^\gamma$, $\gamma\ge0$, the noiseless
excess is of order $C^{\min(\xi,\gamma)-1}$ as $C\downarrow0$.
Independent clocks correspond to $\gamma=\infty$.
For $n\asymp C^\beta$ add $2\max(0,\nu-\beta)$ to the exponent,
where $\nu=1-\xi$ for the sum and $\nu=1+\xi$ for the average.
\paragraph{Proof.}
The clock terms scale as $C^{\xi-1}$ and $C^{\gamma-1}$
when present, both positive for small $C$. Signal variance scales
as $Npv$ or $pv/N$, so the attenuation is of order
$(1+C^{\beta-\nu})^{-2}$. For one desk the observed excess equals
$p v^2(\kappa_G-3p)/(n+pv)^2$. For one desk, fixed $n>0$ gives excess tending to zero, whereas
$n=\lambda\sqrt p$, $\lambda>0$, gives limit $\kappa_Gv^2/\lambda^2$.
All statements use observations resolving the active phase. \hfill$\square$

\section{A mechanism-design converse}
The envelope of Chapter~\ref{sec:cap} bounds the surplus of solvent
profiles. This section restates it as a constraint on a designer who
may add transaction charges and a terminal forfeiture, and records the
ceiling for a capacity that is fixed in advance.
\paragraph{Definition (competitive market).}
Let $d\mu_t=-a\mu_t\,dt+\sqrt\Sigma\,dW_t$ be stationary,
$M=\Sigma/(2a)$, and $dQ_t=\theta_t\,dt+\sigma\,dZ_t$,
with independent Brownian drivers, $a,\Sigma,\sigma>0$ and
progressively measurable $\theta$ square integrable on finite
horizons in time and expectation. Write $\mathcal Q_t$ for the
public flow filtration and $P_t=E[\mu_t\mid\mathcal Q_t]$.
Capacity $T>0$ is fixed in advance. With nonnegative transaction
charges $q_t$, forfeiture $F_H\ge0$, $k>0$ and outside rate $f\ge0$,
participation requires $\liminf_{H\to\infty}U_H\ge f$, where
\[
 U_H=\frac1H E\left[\int_0^H
 \left(\theta_t(\mu_t-P_t)-\frac{\theta_t^2}{2T}-q_t\right)dt
 -F_H\right]-kT .
\]
Assume all finite-horizon expectations exist. For $0<u<M$ put
\[
 A(u)=\Sigma-2au,\qquad
 J(u,T)=\sigma\sqrt{A(u)}-\frac{\sigma^2 A(u)}{2Tu}-kT .
\]
\paragraph{Lemma (entry and deviation endpoints).}
The unique capacity maximizing $J$ and its value are
\[
 T(u)=\sigma\sqrt{\frac{A(u)}{2ku}},\qquad
 j(u)=\sigma\sqrt{A(u)}(1-\sqrt{2k/u}).
\]
Assume $2k<M$ and $0\le f<\max j$. Let $v_0=V_{\rm comm}(k,f)$ be the lower solution of $j(u)=f$.
Then $v_0\ge2k$ with equality exactly for $f=0$.
For $T_0=T(v_0)$ the unique maximizer $w$ of $J(\cdot,T_0)$
lies strictly above $v_0$. Increasing $k$ within strict feasibility
raises $v_0,w$ and lowers $T_0$.
\paragraph{Proof.}
For $B=\sigma^2A(u)/(2u)$ the cost excess above $2\sqrt{Bk}$
is $(\sqrt{B/T}-\sqrt{kT})^2$, vanishing only at $T(u)$. Differentiation gives
$2u^{3/2}\sqrt{A(u)}\,j'(u)/\sigma=\Sigma\sqrt{2k}-2au^{3/2}$.
Thus $j$ increases up to $(M\sqrt{2k})^{2/3}\in(2k,M)$ and
decreases thereafter. It is negative below $2k$, zero at $2k$
and tends to zero at $M$. Hence the first crossing is unique
on the increasing branch, including $f=0$. Since $J_T(u,T(u))=0$,
$j'=J_u$ there and $\partial_k j=-T(u)$. At $v_0$, $J_u>0$, whereas
\[
 J_u=-\frac{a\sigma}{\sqrt{A(u)}}+\frac{\sigma^2\Sigma}{2Tu^2},
 \qquad
 J_{uu}=-\frac{a^2\sigma}{A(u)^{3/2}}-\frac{\sigma^2\Sigma}{Tu^3}<0 .
\]
Since $J_u\to-\infty$ at $M$, the maximizer is interior.
Implicit differentiation gives $v_0'(k)=T_0/j'(v_0)>0$.
Since $T_0^2=\sigma^2(\Sigma/v_0-2a)/(2k)$, $T_0$ decreases strictly.
At fixed $u$, lowering $T$ raises $J_u$, hence shifts its zero right.
This comparison applies to deterministic capacity surcharges. \hfill$\square$
\paragraph{Assumption (variance dynamics).}
The conditional Gaussian filter has absolutely continuous variance
$V_t\in[\underline v,M]$, $\underline v>0$, with
\[
 \dot V_t=\Sigma-2aV_t-c_t^2/\sigma^2,\qquad
 c_t=\operatorname{Cov}(\mu_t,\theta_t\mid\mathcal Q_t).
\]
Write $[X]_H=H^{-1}E\int_0^H X_t\,dt$ and assume $[V]_H\to v\in(0,M)$.
\paragraph{Theorem (participation floor).}
Let $\bar F=\liminf_{H\to\infty}E F_H/H$. Then
\[
 \limsup_{H\to\infty}U_H\le J(v,T)-\bar F\le j(v)-\bar F .
\]
Participation is impossible if $f+\bar F>\max j$. Otherwise it
requires $v\ge V_{\rm comm}(k,f+\bar F)\ge v_0$, with the two roots identified at the maximum.
\paragraph{Proof.}
Expected revenue under competitive pricing is $E c_t$.
By Cauchy--Schwarz and the integrated variance equation,
\[
 [c]_H\le\sqrt{[c^2]_H}
 =\sigma\sqrt{\Sigma-2a[V]_H-E(V_H-V_0)/H}.
\]
Conditional Cauchy--Schwarz gives $E[\theta_t^2\mid\mathcal Q_t]\ge c_t^2/V_t$.
Integrating the equation divided by $V_t$ and using Jensen yields
\[
 [\theta^2]_H\ge\sigma^2
 \left(\frac{\Sigma}{[V]_H}-2a-\frac{E\log(V_H/V_0)}H\right).
\]
Both endpoint contributions vanish since their numerators are bounded
by $M-\underline v$ and $\log(M/\underline v)$ respectively.
Taking the upper limit of revenue less costs subtracts at least
the lower limit of each cost. Drop the nonnegative charges to obtain
the stated payoff ceiling. Thus participation gives $j(v)\ge f+\bar F$,
which requires feasibility and the asserted lower crossing. \hfill$\square$
\paragraph{Remark (scope).}
The Gaussian filter and its absolutely continuous variance equation
are assumptions on the strategy. A martingale term in the conditional variance would change the
logarithmic calculation. A price different from the public conditional
mean introduces $E[\theta_t(E[\mu_t\mid\mathcal Q_t]-P_t)]$
in revenue. The hypotheses control both terms explicitly.
The floor $v\ge V_{\rm comm}(k,f+\bar F)$ itself does not need the
Gaussian assumption when the long-run averages exist: nonnegative
charges only lower the surplus, so it follows from the rented-capacity
envelope of Chapter~\ref{sec:cap}, which is proved there without
Gaussianity. The assumption is used here for the ceiling $J(v,T)$ at a
capacity fixed in advance.

\section{What an audit can enforce}
\paragraph{Assumption (a pair of observable laws).}
Fix $v\in[v_0,w]$ and a horizon $H$. Suppose compliance and an
admissible deviation induce the same law of $X=(Q_{[0,H]},S)$,
where $S$ is a secret independent audit time.
The observed mark is $Y=\mu_S+\tau\zeta$ for independent standard
normal $\zeta$ and $\tau>0$. Let $P_v,P_w$ denote laws of $(X,Y)$.
Assume the deviation earns the pre-forfeiture gain per unit time
$G(v)=J(w,T_0)-J(v,T_0)$. This is a payoff hypothesis on the pair.
Equality of innovation laws alone does not give equality of raw flows.
A charge depending on individual orders must enter the gain separately.
\paragraph{Theorem (bounded transfers).}
For any measurable mark-dependent forfeiture $0\le F\le Hz$,
$z\ge0$, the largest possible expected transfer difference per
unit time is $z\,d(v)$, where $d(v)=\sup_A|P_w(A)-P_v(A)|$.
Any additional transfer depending only on $X$ cancels.
If regret $R_H(v)$ is the supremum of net gains over admissible
deviations including compliance, then
\[
 R_H(v)\ge [G(v)-z\,d(v)]_+,\qquad
 G(v)-R_H(v)\le\min(G(v),z\,d(v)).
\]
\paragraph{Proof.}
With respect to $P_w+P_v$ write the density difference as $h$.
Since $\int h=0$, the largest absolute integral over a set is
$\int h_+$, attained on $\{h>0\}$. Thus $\int(F/H)h\le z\int h_+$
with equality for $F=Hz{\bf1}_{h>0}$. The common marginal makes
any integrable flow transfer difference zero. Compliance gives zero
gain and deviation gives at least $G-zd$, proving both inequalities. \hfill$\square$
\paragraph{Corollary (pointwise and uniform floors).}
Let $J_0^{-1}$ invert $J(\cdot,T_0)$ on $[v_0,w]$. Exact incentive compatibility requires
\[
 v\ge J_0^{-1}\big(\max\{f,J(w,T_0)-z\,d(v)\}\big).
\]
For a family of such pairs indexed by $v\in I\subseteq[v_0,w]$
one may replace $z\,d(v)$ by $\sup_{u\in I}z\,d(u)$ for a common necessary floor.
\paragraph{Proof.}
Indeed $R_H=0$ implies $G\le zd$, or
$J(v,T_0)\ge J(w,T_0)-zd$. Also $J(v,T_0)\ge f$ on this branch.
The maximum is in $[f,J(w,T_0)]$, so inversion preserves order,
and increasing the allowance only weakens the bound. \hfill$\square$
\paragraph{Remark (admissibility).}
The pair and its gain are assumptions. Maximizing one difference gives no guarantee of
participation or deterrence against all deviations. For a single
bond of rate $C$ the same bound holds with $z=C$; this is the case of
one deviation in Theorem~5.20 of Chapter~\ref{sec:timing}. The regret
$R_H(v)$ of this section is defined by the displayed supremum and is
not the rent $R_H(v,C,z)$ of that chapter, which is an infimum over
mechanisms.
\paragraph{Proposition (information in the flow record).}
Suppose conditional on $X$ the latent mark under law $i=v,w$
is Gaussian with mean $m_i(X)$ and constant variance $b_i\ge0$.
Assume $D=m_w(X)-m_v(X)\sim N(0,s^2)$, $s>0$.
Set $U=\tau^2+b_v$, $W=\tau^2+b_w$ and $L(r)=(r-1-\log r)/2$. The
order symbols refer to $\tau\to\infty$ with $b_v,b_w,s$ fixed. For the full record,
\[
 D_{\rm KL}(P_v\Vert P_w)=L(U/W)+\frac{s^2}{2W}
 =\frac{s^2}{2\tau^2}+O(\tau^{-4}),\qquad
 d(v)=\frac{s}{\pi\tau}+O(\tau^{-2}).
\]
Retaining only $Y-m_v(X)$ gives centered normal variances $U$
and $B=W+s^2$. If $B>U$, the corresponding divergence and distance are
\begin{align*}
 D_1&=L(U/B)=\frac{(b_w+s^2-b_v)^2}{4\tau^4}+O(\tau^{-6}),\\
 d_1&=2[\Phi(t_*/\sqrt U)-\Phi(t_*/\sqrt B)],\qquad
 t_*^2=\frac{UB\log(B/U)}{B-U},
\end{align*}
where $\Phi$ is the standard normal distribution function. In particular $d_1=\Theta(\tau^{-2})$.
\paragraph{Proof.}
Against the common law of $X$ times Lebesgue measure the joint
densities are the conditional normal densities. Integrating their
positive difference or their log ratio weighted by the first gives
the respective conditional averages. Under compliance the centered
residual $R=Y-m_v(X)$ has conditional moments $0,U$ of orders one
and two. The mean log ratio is $[\log(W/U)+E((R-D)^2\mid X)/W-1]/2=L(U/W)+D^2/(2W)$.
Use $ED^2=s^2$, $1/W=\tau^{-2}+O(\tau^{-4})$ and $L(1+t)=t^2/4+O(t^3)$.
For a normal density $p_b$ of fixed mean $m$ and variance $b$,
$\partial_b p_b=p_b((y-m)^2/b-1)/(2b)$ has integral norm at most
$1/b$. Integrating from $\tau^2$ to $\tau^2+b_i$ bounds the
distance by $b_i/(2\tau^2)$ since total variation is half the
integral norm. The triangle inequality thus permits replacing both
variances by $\tau^2$ with error $O(\tau^{-2})$ uniformly in $D$.
The resulting densities cross at the midpoint for $D\ne0$, giving
distance $2\Phi(|D|/(2\tau))-1$, also valid at $D=0$.
Taylor expansion with bounded third derivative and $E|D|^3<\infty$
gives $E|D|/(\sqrt{2\pi}\tau)=s/(\pi\tau)$ to leading order.
Under deviation $R-D$ has constant conditional law $N(0,W)$,
hence is independent of $D$. Their sum has variance $B$ and is
Gaussian. Substitution of $t=(U-B)/B$ gives the expansion of $D_1$.
The log density ratio is $[\log(B/U)-y^2(1/U-1/B)]/2$, positive on $(-t_*,t_*)$,
giving the displayed distance by integration. Since
$\log(1+t)\sim t$ at zero, $t_*/\sqrt U\to1$ and
$\sqrt{B/U}-1\sim(B-U)/(2\tau^2)$. The mean value theorem gives
$d_1\sim\phi(1)(B-U)/\tau^2$. \hfill$\square$
\paragraph{Remark (Gaussian boundary).}
These rates hold for fixed $b_v,b_w,s$ as $\tau\to\infty$.
For $B=U$ the marginal laws coincide. With date-dependent parameters
one must average the conditional full-record distances over dates.
The expansion for a single normal marginal assumes constant parameters.
\section{Batch clearing and quote staleness}
\paragraph{Definition (two quote conventions).}
At a clearing date $t_n=n\Delta$, $\Delta>0$, let $m_n$ be the
conditional mean of the stationary OU fundamental given batch
observations through $t_n$. Write $v_p(\Delta)=E(\mu_{t_n}-m_n)^2$
in stationarity. Between clearings assume no new public information
and future OU shocks independent of the past. At elapsed time $s$
the propagated quote is $e^{-as}m_n$ and the frozen quote is $m_n$.
\paragraph{Theorem (time-averaged error).}
Put $u=a\Delta$ and $D=M-v_p(\Delta)$. The respective mean
squared errors averaged uniformly over a batch are
\[
 V_P=M-D\mathcal A(2u),\qquad
 V_F=M+D(1-2\mathcal A(u)).
\]
Their difference is $D\int_0^1(1-e^{-ut})^2\,dt =D(u^2/3-u^3/4+O(u^4))$ near zero.
If $v_p$ is nondecreasing with $v_p(0+)<M$, both infima equal
$v_p(0+)$ and neither is attained at positive spacing.
\paragraph{Proof.}
Orthogonality gives $E m_n^2=D$. The propagated prediction error
has variance $M-De^{-2as}$ and is orthogonal to $m_n$.
Indeed $\mu_{t_n+s}=e^{-as}\mu_{t_n}+\eta_s$ with independent
innovation variance $M(1-e^{-2as})$. The residual is orthogonal
to the quote by conditional expectation. Freezing therefore adds
$D(1-e^{-as})^2$. Average in $s$ and integrate
$(1-e^{-ut})^2=u^2t^2-u^3t^3+O(u^4)$ uniformly for $0\le t\le1$.
Since $\mathcal A(2u)<1$ for $u>0$ and $0\le D\le M-v_p(0+)$,
$V_F\ge V_P>v_p(0+)$ under the stated assumptions.
Both converge to the lower endpoint. \hfill$\square$
\paragraph{Remark (loss of monotonicity).}
The strictly decreasing function $\mathcal A$ crosses $1/2$ at
the unique positive root $u_c$ of $1-e^{-u}=u/2$, since
$\mathcal A(u)=(1-e^{-u})/u$ decreases from one to zero by its
integral representation. Beyond it the derivative
$-v_p'(\Delta)(1-2\mathcal A(u))-2aD\mathcal A'(u)$
is negative for sufficiently steep increases of $v_p$.
Thus $V_F$ need not be monotone in the spacing even when $v_p$ is, and
the infimum statement of the theorem does not rely on such monotonicity.
\paragraph{Assumption (cost per clearing).}
Let $k_{\max}>k$ be the endpoint of strict entry feasibility for
fixed $f$. A cost $c>0$ per batch raises the capacity rate to
$k+c/\Delta$. For $\Delta\le c/(k_{\max}-k)$ specify no entry and
error $M$. Otherwise assume $v_p(\Delta)=v_0(k+c/\Delta)$.
\paragraph{Remark (entry convention).}
This posterior rule and inactivity at indifference are assumptions.
The threshold exists since substitution at the maximizer gives
$\max j=\sigma\sqrt\Sigma(1-(2k/M)^{1/3})^{3/2}$ for $2k<M$,
strictly decreasing to zero at $M/2$. For $f=0$ set $k_{\max}=M/2$.
\paragraph{Theorem (optimal spacing).}
Write $v_i=v_0^{(i)}(k)$ for $i=1,2$, $D_0=M-v_0(k)$ and $x_0=\sqrt{v_1/(aD_0)}$.
For all sufficiently small $c>0$ each criterion has a unique
global minimizer. Both satisfy $\Delta^*=x_0\sqrt c+O(c)$ and
\[
 \Delta_F^*-\Delta_P^*=-\frac{v_1}{3D_0}c+O(c^{3/2}).
\]
For $c\ge u_c(k_{\max}-k)/a$, no active frozen quote improves on the no-entry value.
\paragraph{Proof.}
Set $s=\sqrt c$, $\Delta=xs$. On compact subintervals of $x>0$,
Taylor expansion for either error yields
\begin{align*}
 \frac{V(xs)-v_0(k)}s&=F_0(x)+sF_1(x)+O(s^2),\\
 F_0(x)&=v_1/x+aD_0x,\\
 F_1(x)&=v_2/(2x^2)-av_1-\lambda a^2D_0x^2,
\end{align*}
with $\lambda=2/3$ for propagation and $1/3$ for freezing.
Indeed the multiplier of $M-v_p$ is $-1+u-\lambda u^2+O(u^3)$
by integrating the exponential series, and $v_p=v_0(k)+sv_1/x+s^2v_2/(2x^2)+O(s^3)$.
For $x\ge x_->0$, $s<x_-(k_{\max}-k)$ ensures entry.
The lower root is smooth by $j'(v_0)>0$. On a compact interval
all mixed derivatives through three in $s$ and two in $x$ are
bounded for small $s$, so Taylor's integral remainder gives the
same order after up to two $x$ derivatives.

For $x\le x_-$ on the active branch, either error is at least
$v_0(k+s/x_-)$ by monotonicity of the entry floor.
On the active branch $V_F\ge V_P\ge v_p$ and $M-v_p\le D_0$.
Thus for $x\ge x_+$ decreasing $\mathcal A$ bounds either error below by
$M-D_0\mathcal A(2ax_+s)$. Choose $x_-<x_0<x_+$ so that
$v_1/x_-$ and $aD_0x_+$ both exceed $F_0(x_0)+1$.
After subtracting $v_0(k)$ and dividing by $s$, these bounds tend
to $v_1/x_-$ and $aD_0x_+$, while inactivity costs $D_0/s$ and
the candidate tends to $F_0(x_0)$. Hence the minimum on the compact
interval is global and interior. There $F_0''\ge2v_1/x_+^3>0$
ensures strict convexity for small $s$. The implicit function theorem at $F_0'(x_0)=0$ gives
\[
 \Delta^*=sx_0-s^2 F_1'(x_0)/F_0''(x_0)+O(s^3).
\]
Here $F_0'=aD_0-v_1/x^2$, and differentiating the stationary
equation at $s=0$ gives $x'(0)=-F_1'(x_0)/F_0''(x_0)$.
The derivative difference for $F_1$ is $2a^2D_0x_0/3$,
so division by $2v_1/x_0^3$ gives $v_1/(3D_0)$. For the large-cost claim
every active spacing has $a\Delta>u_c$, so $V_F\ge M$. \hfill$\square$
\paragraph{Remark (formal scope).}
Lean checks the discrete probability and supermartingale inequalities
in \texttt{DiscreteVilleThermo} and algebraic implications from
evidence bounds to bond and regret constraints in
\texttt{EvidenceDecayCore} and \texttt{SmallBondRegret}.
The filtering equation, continuous stochastic calculus, delayed
variance dynamics, cycle optimization, Gaussian observation laws
and batch asymptotics here rely on analytic arguments.

\ifdefined\MechanismStandalone
  \end{document}
\fi

\part*{Extensions}\addcontentsline{toc}{part}{Extensions}
\chapter[A joint budget theorem]{A joint budget theorem for research, capacity and entry}\label{ch:joint}

\begingroup\sloppy
\providecommand{\E}{}\renewcommand{\E}{\mathbb{E}}
\providecommand{\av}[1]{}\renewcommand{\av}[1]{\langle #1\rangle}
\providecommand{\cG}{}\renewcommand{\cG}{\mathcal{G}}
\providecommand{\cQ}{}\renewcommand{\cQ}{\mathcal{Q}}
\providecommand{\bG}{}\renewcommand{\bG}{\mathbb{G}}
\providecommand{\bF}{}\renewcommand{\bF}{\mathbb{F}}
\providecommand{\hmu}{}\renewcommand{\hmu}{\hat\mu}
\providecommand{\VJ}{}\renewcommand{\VJ}{V_{\mathrm J}}
\providecommand{\FcJ}{}\renewcommand{\FcJ}{F_{\mathrm c}}
\noindent
The cost-of-information bound of Chapter~\ref{sec:law} and the
rented-capacity envelope of Chapter~\ref{sec:cap} were each proved with
the other cost set to zero. In a market that faces both, three bills
are paid before an informed order reaches the price: someone produces
the information, someone holds the capacity to execute, and each trader
covers the fixed cost of being present. All three are paid out of the
rent that the remaining pricing error leaves to informed orders, and
that rent is capped because the fundamental keeps moving and order flow
is noisy. This chapter puts the three costs and the cap in one
continuous-time economy. The dynamic results require a Gaussian
Ornstein--Uhlenbeck fundamental, linear Gaussian research channels with
a cost linear in precision, constant committed capacities and long-run
average payoffs; the equilibrium part is restricted to stationary
linear profiles.
\par\medskip

\section{The question}

Models of informational efficiency usually charge the informed side of the
market one cost at a time. The cost of information gives a bound of the
\citet{grossmanstiglitz1980} type: the price must leave enough error for the
buyer of a signal to recover its fee. A cost of trading capacity gives a
different bound: a trader who rents the ability to execute cannot remove
errors smaller than the rent. A fixed cost of presence determines how many
traders share the rent, as in entry versions of \citet{kyle1985}. Finally, when the
fundamental moves, noisy order flow can transmit information only at a finite
rate, which caps the revenue available to pay any of these costs.

Bounds proved in separate models cannot be added. Each is derived with the
other costs set to zero, and it is not clear in advance whether a market that
faces all of them is constrained by the largest of the separate bounds, by
their sum, or by something else. The purpose of this chapter is to answer the
question inside one economy. The answer is that the long-run pricing error
\(V\) of every regular solvent profile satisfies
\begin{equation}\label{jt:eq:intro}
 V\;\ge\; s(R)+\frac{2k}{\bigl(1-(Nf+\chi R)/c(V)\bigr)^{2}},
 \qquad c(V)=\sigma_z\sqrt{\Sigma-2aV},
\end{equation}
where \(R\) is the pooled precision rate of all research, \(s(R)\) the error
of the best estimate that research permits, \(\chi\) the unit cost of
precision, \(k\) the rental rate of capacity, \(f\) the fixed flow cost of each
of the \(N\) entrants, and \(c(V)\) the largest revenue that order flow with
noise intensity \(\sigma_z\) can pay at error \(V\) when the fundamental has
diffusion \(\Sigma\) and mean reversion \(a\). The first term is what nobody
knows. The second is what those who know cannot afford to trade away. The
research bill \(\chi R\) appears inside the second term: better information
lowers \(s(R)\) but raises the markup on the capacity wedge. Minimizing over
\(R\) gives a floor \(\VJ\) that is strictly larger than the sum of the
single-cost floors (Theorem~\ref{jt:thm:joint}, part~C). The bound comes
from a budget identity in which the gap between the maximal rent at the
realized error and the fixed bills is written as a sum of five slack
terms; the content of part~A is that each of them is nonnegative. The
bound is attained by an explicit profile (part~B), has a closed form
when the fundamental is a Brownian motion (part~C), and separates
regimes in which the market is inviable, collapsed, bounded by entry
cost, or bounded by the financing of research (part~D). For a
mean-reverting fundamental, part~E solves the strategic game with free
entry and a jointly financed report within stationary linear profiles;
there, research cost caps the number of insiders even when entry is
free.

Section~\ref{jt:sec:model} defines the economy. Section~\ref{jt:sec:theorem} states
the theorem. Sections~\ref{jt:sec:proofA} to~\ref{jt:sec:proofE} prove it.
Section~\ref{jt:sec:verification} reports the numerical and formal checks and
Section~\ref{jt:sec:scope} lists what is not proved. Section~\ref{mod:fl}
adds batch auctions and the announcement deadline of
Chapter~\ref{sec:strategic} to the economy, and gives the sharp constant
in the superadditivity statement C3 for a Brownian fundamental.

\section{The economy}\label{jt:sec:model}

\begin{definition}[Fundamental, order flow and price]\label{jt:def:market}
Fix \(a\ge0\), \(\Sigma>0\), \(\sigma_z>0\). On a filtered probability space
\((\Omega,\bF,P)\) carrying independent standard Brownian motions
\(W^\mu\), \(W\) and \((B_j)_{j\in J}\), with \(J\) finite, the fundamental
\(\mu\) and the cumulative order flow \(Q\) satisfy
\[
 d\mu_t=-a\mu_t\,dt+\sqrt{\Sigma}\,dW^\mu_t,\qquad
 dQ_t=x_t\,dt+\sigma_z\,dW_t,\qquad Q_0=0,\qquad x_t=\sum_{i=1}^N x_{i,t}.
\]
Here \(x_i\) is the order rate of insider \(i\) and \(\sigma_zW\) is noise
trading. The public filtration is \(\cQ_t=\cQ_0\vee\sigma(Q_u:u\le t)\). A
competitive market maker sets
\[
 p_t=\E[\mu_t\mid\cQ_t],\qquad e_t=\mu_t-p_t .
\]
\end{definition}

\begin{definition}[Research]\label{jt:def:research}
An elementary research channel \(j\in J\) with precision rate \(\rho_j>0\) is
the process
\[
 dY_{j,t}=\sqrt{\rho_j}\,\mu_t\,dt+dB_{j,t},\qquad Y_{j,0}=0 .
\]
A channel is non-rival: once produced it may be observed by any set of
insiders. Producing channel \(j\) costs \(\chi\rho_j\) per unit time,
\(\chi>0\). Insider \(i\) observes the channels in \(J_i\subseteq J\). The
pooled rate is \(R=\sum_{j\in J}\rho_j\) and the aggregate research
expenditure per unit time is a number \(C_R\ge\chi R\). The inequality allows
duplication, fees above cost and waste.
\end{definition}

\begin{definition}[Information]\label{jt:def:info}
Let \(\bG_0\) be a \(\sigma\)-field such that \((\bG_0,\mu_0)\) is
independent of \((W^\mu,W,(B_j))\) and, conditionally on \(\bG_0\),
\(\mu_0\) is Gaussian with deterministic
variance \(\varsigma_0\in[0,\infty)\), and \(\E\mu_0^2<\infty\). Put
\[
 \bG_t=\bG_0\vee\sigma\bigl(Y_{j,u},W_u:\ j\in J,\ u\le t\bigr),
 \qquad
 \cG^i_t=\cG^i_0\vee\sigma\bigl(Y_{j,u},Q_u:\ j\in J_i,\ u\le t\bigr),
\]
with \(\cQ_0\subseteq\cG^i_0\subseteq\bG_0\). The filtration \(\bF\) is
generated by \(\bG\) and \(\mu\).
\end{definition}

\begin{definition}[Capacity, entry, profiles]\label{jt:def:profile}
Insider \(i\) rents a constant capacity \(T_i>0\) at rate \(kT_i\), \(k>0\),
pays the execution cost \(x_{i,t}^2/(2T_i)\) per unit time, collects the gross
trading gain \(x_{i,t}(\mu_t-p_t)\) per unit time, and pays a fixed flow
charge \(f\ge0\) for being present. A \emph{profile} consists of the number
\(N\ge1\) of entrants, the channels and their assignment, the capacities, and
order rates \(x_1,\dots,x_N\) such that each \(x_i\) is progressively
measurable with respect to \(\bG\), adapted to \(\cG^i\), and satisfies
\(\E\int_0^H x_{i,t}^2\,dt<\infty\) for every \(H\). Write
\(T=\sum_iT_i\), \(F=Nf\), and, for a process \(Z\),
\(\av{Z}_H=H^{-1}\E\int_0^HZ_t\,dt\). A profile is \emph{regular} if the limits
\[
 V=\lim_{H\to\infty}\av{e^2}_H,\qquad
 m_i=\lim_{H\to\infty}\av{x_ie}_H,\qquad
 X_i=\lim_{H\to\infty}\av{x_i^2}_H
\]
exist and are finite and \(\E[e_H^2]/H\to0\). Put \(m=\sum_im_i\). The
\emph{aggregate net surplus} of a regular profile is
\[
 \Pi=\sum_{i=1}^N\Bigl(m_i-\frac{X_i}{2T_i}-kT_i-f\Bigr)-C_R ,
\]
and the profile is \emph{solvent} if \(\Pi\ge0\).
\end{definition}

Solvency is the only equilibrium requirement used in parts A to D of the
theorem. It is implied by any arrangement in which every insider's long-run
average profit net of research fees is nonnegative and the fees cover the
research expenditure. It does not presuppose optimal behaviour, linear
strategies, or a particular allocation of the research bill. The quantity
\(V\) is the long-run mean squared pricing error.

\begin{remark}[Restrictions built into the definitions]\label{jt:rem:restrictions}
(i) The fundamental is a Gaussian Ornstein--Uhlenbeck process, a Brownian
motion when \(a=0\). (ii) Research is a finite family of linear Gaussian
channels with independent noises, and its cost is linear in the precision
rate. (iii) Capacities and research rates are constant over time. (iv) The
execution cost is quadratic and insiders are risk neutral. (v) Payoffs are
long-run averages, and the trading gain is the flow \(x(\mu-p)\). (vi) When
\(a>0\) the condition \(\E[e_H^2]/H\to0\) holds automatically, because
\(\E e_H^2\le\E\mu_H^2\le\max\{\E\mu_0^2,\Sigma/(2a)\}\).
\end{remark}

\paragraph{Notation.}
Throughout, \(\kappa=2k\) and
\[
 A(v)=\Sigma-2av,\qquad c(v)=\sigma_z\sqrt{A(v)},\qquad
 V_0=\frac{\Sigma}{2a}\ \ (V_0=\infty\text{ if }a=0),\qquad
 \bar c=\sigma_z\sqrt{\Sigma}.
\]
For \(R>0\) let \(s(R)\) be the positive root of \(Rs^2+2as-\Sigma=0\), and
put \(s(0)=V_0\):
\[
 s(R)=\frac{\Sigma}{a+\sqrt{a^2+R\Sigma}},\qquad
 \rho(s)=\frac{A(s)}{s^2}\quad(0<s<V_0),
\]
so that \(\rho\) is the inverse of \(s\). The function \(\rho\) is strictly
decreasing and strictly convex on \((0,V_0)\), since
\(\rho'(s)=-2(\Sigma-as)/s^3<0\) and \(\rho''(s)=(6\Sigma-4as)/s^4>0\) there.
On the domain
\[
 \mathcal D=\{(V,s):\ s>0,\ s+\kappa\le V<V_0\}
\]
define the \emph{joint surplus function} and its envelope
\[
 \Psi(V,s)=c(V)\Bigl(1-\sqrt{\frac{\kappa}{V-s}}\Bigr)-\chi\rho(s),
 \qquad
 \Phi^*(V)=\sup_{0<s\le V-\kappa}\Psi(V,s)\quad(\kappa<V<V_0),
\]
and for \(F\ge0\) the \emph{joint floor}
\[
 \VJ(F)=\inf\{V\in(\kappa,V_0):\ \Phi^*(V)\ge F\},\qquad\inf\emptyset=\infty .
\]

\section{The joint theorem}\label{jt:sec:theorem}

\begin{theorem}[Joint budget theorem]\label{jt:thm:joint}
Consider the economy of Definitions~\ref{jt:def:market} to~\ref{jt:def:profile}
with \(a\ge0\), \(\Sigma,\sigma_z,\chi,k>0\) and \(f\ge0\).

\smallskip\noindent\emph{A. Budget identity and bound.}
Let a regular solvent profile have \(N\ge1\) entrants, pooled research rate
\(R\), total capacity \(T\) and long-run pricing error \(V\). Put
\(G=V-s(R)\) and \(r=\sqrt{\kappa/G}\). Then \(R>0\), \(G>\kappa\),
\(0<m\le c(V)\), \(V<V_0\), and
\begin{equation}\label{jt:eq:identity}
\begin{aligned}
 c(V)(1-r)-(F+\chi R)
 ={}&\Pi+(C_R-\chi R)+\bigl(c(V)-m\bigr)(1-r)\\
 &+\frac{(m-rGT)^2}{2TG}
 +\Bigl(\sum_{i=1}^N\frac{X_i}{2T_i}-\frac{m^2}{2TG}\Bigr),
\end{aligned}
\end{equation}
where each of the five terms on the right is nonnegative. Consequently
\begin{equation}\label{jt:eq:J}
 Nf+\chi R\;\le\;c(V)\Bigl(1-\sqrt{\frac{2k}{V-s(R)}}\Bigr),
 \qquad\text{that is,}\qquad
 V\ge s(R)+\frac{2k}{\bigl(1-(Nf+\chi R)/c(V)\bigr)^2},
\end{equation}
and \(2(Nf+C_R+kT)\le T\,(V-s(R))\). In particular
\((V,s(R))\in\mathcal D\), \(\Psi(V,s(R))\ge Nf\) and \(V\ge\VJ(Nf)\ge\VJ(f)\).
The strategies need not be linear and the conditional laws need not be
Gaussian.

\smallskip\noindent\emph{B. Sharpness.}
Let \(s>0\) and \(s+\kappa<V<V_0\), let \(N\ge1\), and let the initial
information be stationary in the sense of Definition~\ref{jt:def:stationary}.
There is a regular profile in which \(N\) insiders share one channel of rate
\(\rho(s)\) and trade linearly on their common estimate, whose long-run
pricing error is \(V\), whose research expenditure is \(\chi\rho(s)\), and
for which all terms on the right of \eqref{jt:eq:identity} other than \(\Pi\)
vanish, so that \(\Pi=\Psi(V,s)-Nf\). Hence, when the initial
information may be chosen stationary for the pair \((s,V-s)\) of the
profile, the set of long-run pricing errors of regular solvent profiles
with \(N\) entrants is exactly \(\{V\in(\kappa,V_0):\Phi^*(V)\ge Nf\}\);
the inclusion in this set holds for every initial information by part~A.

\smallskip\noindent\emph{C. The joint floor.}
\begin{enumerate}
\item[(C1)] For each \(V\), \(\Psi(V,\cdot)\) is strictly concave on
\((0,V-\kappa]\). If \(\Phi^*(V)\ge0\), the supremum is attained at a unique
interior point \(s^*(V)\), characterized by
\begin{equation}\label{jt:eq:foc}
 \frac{c(V)\sqrt{\kappa}}{2\,(V-s)^{3/2}}=\frac{2\chi(\Sigma-as)}{s^3}.
\end{equation}
\item[(C2)] If \(\{V:\Phi^*(V)\ge F\}\) is nonempty, then \(\VJ(F)\) is
attained: there is a unique \(s_{\mathrm J}=s^*(\VJ(F))\) with
\(\Psi(\VJ(F),s_{\mathrm J})=F\), and \(\VJ\) is strictly increasing in each
of \(F\), \(\chi\) and \(k\) on the set where it is finite.
\item[(C3)] (Superadditivity.) Let
\(V_{\mathrm I}(F)=\min\{s\in(0,V_0):\chi\rho(s)+F\le c(s)\}\) be the floor
with costly research and free capacity, and
\(V_{\mathrm{IV}}(F)=\min\{g\in[\kappa,V_0):c(g)(1-\sqrt{\kappa/g})\ge F\}\)
the floor with costly capacity and free research. Whenever \(\VJ(F)<\infty\),
\[
 \VJ(F)>V_{\mathrm I}(F)+V_{\mathrm{IV}}(F),
 \qquad
 \VJ(F)>s\Bigl(\frac{\bar c-F}{\chi}\Bigr)+\frac{2k}{(1-F/\bar c)^2}.
\]
The second bound is explicit in the primitives.
\item[(C4)] (Closed form for a Brownian fundamental.) Let \(a=0\) and
\(0\le F<\bar c\). Put \(\theta=\chi\Sigma/\bar c=\chi\sqrt\Sigma/\sigma_z\),
\(\varphi=F/\bar c\) and \(\omega=(4\kappa\theta)^{1/3}\). Then
\begin{equation}\label{jt:eq:closed}
 \VJ(F)=s_{\mathrm J}+g_{\mathrm J},\qquad
 s_{\mathrm J}=\frac{\omega+\sqrt{\omega^2+4(1-\varphi)\theta}}{2(1-\varphi)},
 \qquad g_{\mathrm J}=\frac{\kappa\,s_{\mathrm J}^2}{\omega^2}.
\end{equation}
Here \(V_{\mathrm I}(F)=\sqrt{\theta/(1-\varphi)}\) and
\(V_{\mathrm{IV}}(F)=\kappa/(1-\varphi)^2\).
\end{enumerate}

\smallskip\noindent\emph{D. Regime boundaries.}
\begin{enumerate}
\item[(D1)] (Viability and collapse, \(a>0\).) If \(\Sigma\le4ak\) no regular
solvent profile exists. If \(\Sigma>4ak\) let
\[
 W_1(s)=\sigma_z\bigl(A(s)^{1/3}-(4ak)^{1/3}\bigr)^{3/2}-\chi\frac{A(s)}{s^2},
 \qquad 0<s<V_0-\kappa,
\]
and \(\FcJ=\sup_sW_1(s)\), which is attained whenever \(\FcJ\ge0\). Then \(\sup_{\mathcal D}\Psi=\FcJ\), and a regular solvent profile with aggregate fixed charge
\(F=Nf\) exists (for stationary initial information) if and only if
\(F\le\FcJ\). Moreover \(\FcJ>0\) if and only if
\[
 \chi<\chi_{\mathrm c}:=\sigma_z\max_{0<s<V_0-\kappa}
 \frac{s^2\bigl(A(s)^{1/3}-(4ak)^{1/3}\bigr)^{3/2}}{A(s)} .
\]
For \(F>\FcJ\) no solvent profile has an entrant, and without informed
orders the pricing error converges to the unconditional variance \(V_0\);
if \(\FcJ\ge0\), the smallest attainable error jumps at \(F=\FcJ\) from
\(\VJ(\FcJ)<V_0\) to \(V_0\).
\item[(D2)] (Viability, \(a=0\).) Here \(\sup_{\mathcal D}\Psi=\bar c\) is not
attained, and a regular solvent profile exists if and only if \(F<\bar c\).
\item[(D3)] (Which wedge dominates, \(a=0\).) In \eqref{jt:eq:closed} the
information wedge exceeds the capacity wedge, \(s_{\mathrm J}>g_{\mathrm J}\),
if and only if
\[
 \theta\,(1-\varphi)^3>\frac{125}{256}\,\kappa^2,
 \qquad\text{that is,}\qquad
 \frac{\chi\sqrt\Sigma}{\sigma_z}\Bigl(1-\frac{F}{\sigma_z\sqrt\Sigma}\Bigr)^3
 >\frac{125}{64}\,k^2,
\]
with equality of the two wedges on the boundary.
\item[(D4)] (Binding pattern.) Equality holds in \eqref{jt:eq:J} if and only if
\(\Pi=0\), \(C_R=\chi R\), \(m=c(V)\), \(T=c(V)/\sqrt{\kappa G}\), and
\(X_i=m_i^2/G\) with \(m_i/T_i\) independent of \(i\). On the floor
\(V=\VJ(F)\) all of these hold together with \eqref{jt:eq:foc}.
\end{enumerate}

\smallskip\noindent\emph{E. Strategic entry with a jointly financed report
(\(a>0\)).}
In the game of Definitions~\ref{jt:def:trading} and~\ref{jt:def:club}:
\begin{enumerate}
\item[(E1)] For \(N\ge1\) insiders sharing a report with error \(s\), an
active stationary linear equilibrium exists if and only if \(A(s)>4ak\). It is
unique, symmetric, and optimal for each insider against all admissible
order rates and all capacities. Its pricing error is \(V_N(s)=s+g_N(s)\),
where \(g_N(s)\) is the unique root in \((\kappa,A(s)/(2a))\) of
\begin{equation}\label{jt:eq:gap}
 \sqrt{\frac{g}{\kappa}}-1=\frac{\hat q(g)}{2\bigl[Na+(N-1)\hat q(g)\bigr]},
 \qquad \hat q(g)=\frac{A(s)-2ag}{g},
\end{equation}
and the aggregate operating profit is
\(N\pi_N(s)=c(V_N)\bigl(1-\sqrt{\kappa/g_N}\bigr)\). Both \(g_N(s)\) and
\(N\pi_N(s)\) are strictly decreasing in \(N\), \(g_N(s)\downarrow\kappa\),
and \(g_1(s)^3=\kappa\,(A(s)/2a)^2\).
\item[(E2)] Let \(u_N\) be the per-member value of the research club with
\(N\) members. Then \(u_1=\max\{0,\FcJ\}\), \(u_N\) is strictly decreasing in
\(N\) while positive, and \(u_N=0\) for all
\[
 N\ge\frac12\Bigl(1+\frac{\sigma_z\sqrt{\Sigma}\,(V_0-2k)^2}{4ak\,\chi}\Bigr).
\]
Hence \(\bar N=\max\{N:u_N>0\}\) is finite when \(\chi<\chi_{\mathrm c}\):
research cost bounds the number of insiders even when entry is free.
\item[(E3)] (Entry regimes.) Let \(\chi<\chi_{\mathrm c}\) and \(f>0\). If
\(f>u_1\) nobody enters and the pricing error is \(V_0\). If
\(u_{N+1}<f\le u_N\) for some \(1\le N\le\bar N\), exactly \(N\) insiders
enter. In particular for every \(0<f\le u_{\bar N}\) exactly \(\bar N\)
insiders enter and the outcome does not depend on \(f\).
\item[(E4)] Every equilibrium outcome with \(N^*\ge1\) entrants, report error
\(s^*\) and pricing error \(V^*=s^*+g_{N^*}(s^*)\) satisfies
\(\Psi(V^*,s^*)=N^*u_{N^*}\) and
\[
 V^*\ \ge\ \VJ(N^*u_{N^*})\ \ge\ \VJ(N^*f)\ \ge\ \VJ(f).
\]
For \(N^*=1\) the pair \((V^*,s^*)\) is a maximizer of \(\Psi\) on
\(\mathcal D\), and \(V^*=\VJ(\FcJ)\) if that maximizer is unique.
\end{enumerate}
\end{theorem}

Three comments on the statement. First, \eqref{jt:eq:J} contains each
single-cost bound as a limit. With free research (\(\chi\downarrow0\),
\(R\to\infty\)) it becomes the rented-capacity bound
\(F\le c(V)(1-\sqrt{2k/V})\) of Chapter~\ref{sec:cap}. With free capacity (\(k\downarrow0\)) it becomes
the information-cost bound \(F+\chi\rho(s)\le c(V)\), \(V\ge s\). The
inequality \(2(Nf+C_R+kT)\le T(V-s(R))\) is the cost-of-information bound in
its original form, with capacity in the role of risk tolerance and with the
insiders' informational advantage \(V-s(R)\) in the role of the forecast
improvement. Second, part C3 says that the costs compound: the same rent must
pay for knowing and for trading, so the floor exceeds the sum of the two
floors computed with one cost at a time. For \(a=0\) the excess is
computed in Theorem~\ref{fl:thm:C}: the ratio
\(\VJ/(V_{\mathrm I}+V_{\mathrm{IV}})\) depends on the primitives only
through \(V_{\mathrm{IV}}/V_{\mathrm I}\), and its maximum over all
primitives is the root \(y_\star=1.9051661\ldots\) in \((1,\infty)\) of
\(y^3=(y^2-1)^2\). Third, part E shows where a strategic
market sits relative to the floor. It lies on the surface
\(\Psi(V,s)=N^*u_{N^*}\), where four of the five slack terms vanish, but
strategic insiders choose a point of that surface that is in general not the
one with the smallest \(V\). The trading stage of part E is the linear game
of Chapter~\ref{sec:cap} with the report's innovation rate \(A(s)\) in place
of \(\Sigma\) and the trading gap \(g\) in place of the pricing error:
\eqref{jt:eq:gap} is the equilibrium equation of that chapter after this
substitution, and the first term of \(W_1\), evaluated at \(s=0\), is its
threshold \(F_c\). What part E adds is the proof of optimality against all
admissible order rates and the research choice of the club.

\section{Proof of part A}\label{jt:sec:proofA}

\begin{lemma}[Revenue cap from the moving fundamental]\label{jt:lem:cap}
For every profile and every \(H>0\), with
\(c_t=\E[x_te_t\mid\cQ_t]\),
\[
 \av{c^2}_H=\sigma_z^2\Bigl(A\bigl(\av{e^2}_H\bigr)
 +\frac{\E e_0^2-\E e_H^2}{H}\Bigr),
 \qquad
 \sum_i\av{x_ie}_H=\av{c}_H\le\sqrt{\av{c^2}_H}.
\]
\end{lemma}

\begin{proof}
Fix \(H\). The process \(M_t=e^{at}\mu_t=\mu_0+\int_0^te^{au}\sqrt\Sigma\,
dW^\mu_u\) is a square-integrable \(\bF\)-martingale on \([0,H]\) with
\(\E M_t^2=\E\mu_0^2+\Sigma\int_0^te^{2au}du\). Put
\(P_t=\E[M_t\mid\cQ_t]=e^{at}p_t\). For \(u<t\),
\(\E[P_t\mid\cQ_u]=\E[\E[M_t\mid\bF_u]\mid\cQ_u]=P_u\), so \(P\) is a
square-integrable \(\cQ\)-martingale. The observation \(Q\) has drift \(x\)
with \(\E\int_0^Hx_t^2dt<\infty\), constant diffusion coefficient
\(\sigma_z\), and noise \(W\) that is an \(\bF\)-Brownian motion independent
of \(W^\mu\). The filtering theorem of Fujisaki, Kallianpur and Kunita
\citep[Theorem~8.1]{liptsershiryaev2001} therefore applies to the signal
\(M\) and gives
\[
 P_t=P_0+\int_0^t\frac{\E[M_ux_u\mid\cQ_u]-P_u\E[x_u\mid\cQ_u]}{\sigma_z}\,dI_u
 =P_0+\int_0^t\frac{e^{au}c_u}{\sigma_z}\,dI_u ,
\]
where \(I\) is the innovation process, a \(\cQ\)-Brownian motion, and we used
\(M_u-P_u=e^{au}e_u\). Since \(P\) is a square-integrable continuous
martingale, \(\E P_t^2=\E P_0^2+\E\langle P\rangle_t
=\E P_0^2+\sigma_z^{-2}\int_0^te^{2au}\E c_u^2\,du\). By orthogonality of the
conditional expectation, \(e^{2at}\E e_t^2=\E M_t^2-\E P_t^2\). Hence
\[
 e^{2at}\E e_t^2=\E e_0^2+\int_0^te^{2au}\bigl(\Sigma-\sigma_z^{-2}\E c_u^2\bigr)du .
\]
Thus \(t\mapsto\E e_t^2\) is absolutely continuous with derivative
\(-2a\E e_t^2+\Sigma-\sigma_z^{-2}\E c_t^2\) almost everywhere. Integrating
over \([0,H]\) and dividing by \(H\) gives the identity. For the second
claim, \(\E[x_te_t]=\E c_t\) by the tower property, and the Cauchy--Schwarz
inequality on \([0,H]\times\Omega\) gives \(\av{c}_H\le\sqrt{\av{c^2}_H}\).
\end{proof}

\begin{lemma}[Information floor]\label{jt:lem:info}
Let \(\varsigma\) solve \(\dot\varsigma=\Sigma-2a\varsigma-R\varsigma^2\),
\(\varsigma(0)=\varsigma_0\). For every profile, every insider \(i\) and every
\(t\), with \(\hat e_{i,t}=\E[e_t\mid\cG^i_t]\),
\[
 \E[x_{i,t}e_t]=\E[x_{i,t}\hat e_{i,t}],\qquad
 \E\hat e_{i,t}^2\le\E e_t^2-\varsigma(t).
\]
If \(R>0\) or \(a>0\), then \(\varsigma(t)\to s(R)\) as \(t\to\infty\).
\end{lemma}

\begin{proof}
The first identity holds because \(x_{i,t}\) is \(\cG^i_t\)-measurable. Since
\(p_t\) is \(\cQ_t\)-measurable and \(\cQ_t\subseteq\cG^i_t\), we have
\(\hat e_{i,t}=\E[\mu_t\mid\cG^i_t]-p_t\) and the orthogonal decomposition
\(e_t=(\mu_t-\E[\mu_t\mid\cG^i_t])+\hat e_{i,t}\), so
\(\E\hat e_{i,t}^2=\E e_t^2-\E(\mu_t-\E[\mu_t\mid\cG^i_t])^2\). Every \(x_l\)
is \(\bG\)-progressive, hence \(Q\) is \(\bG\)-adapted and
\(\cG^i_t\subseteq\bG_t\). Therefore
\(\E(\mu_t-\E[\mu_t\mid\cG^i_t])^2\ge\E(\mu_t-\E[\mu_t\mid\bG_t])^2\). Because
\(W\) is independent of \((\bG_0,W^\mu,(B_j))\), conditioning \(\mu_t\) on
\(\bG_t\) is the same as conditioning on \(\bG_0\) and the channels up to
\(t\). If \(R>0\), the process \(\bar Y=R^{-1/2}\sum_j\sqrt{\rho_j}\,Y_j\)
satisfies \(d\bar Y=\sqrt R\,\mu\,dt+d\bar B\) with a Brownian motion
\(\bar B\), and the combinations of the \(Y_j\) orthogonal to it are Brownian
motions independent of \((\mu,\bar Y)\). The conditional law of \(\mu_t\) is
then given by the Kalman--Bucy filter for one observation of rate \(R\)
\citep[Chapter~10]{liptsershiryaev2001}: it is Gaussian with the
deterministic variance \(\varsigma(t)\). If \(R=0\) there is no observation
and the same formula holds. For the limit, when \(R>0\) the right side of the
Riccati equation is a strictly concave quadratic that is positive on
\([0,s(R))\) and negative on \((s(R),\infty)\), so every solution starting in
\([0,\infty)\) converges monotonically to \(s(R)\). When \(R=0\) and \(a>0\)
the equation is linear with limit \(\Sigma/(2a)=s(0)\).
\end{proof}

\begin{proof}[Proof of part A]
\emph{Step 1: \(G\ge0\) and \(R>0\).}
By Lemma~\ref{jt:lem:info}, \(0\le\av{\hat e_i^2}_H\le\av{e^2}_H-
H^{-1}\int_0^H\varsigma\). Suppose \(R=0\). If \(a=0\) then
\(\varsigma(t)=\varsigma_0+\Sigma t\) and the right side tends to
\(-\infty\) because \(V\) is finite, which is impossible. If \(a>0\) the right
side tends to \(V-V_0\), and \(V\le V_0\) because
\(\E e_t^2\le\E(\mu_t-e^{-at}\E[\mu_0\mid\cQ_0])^2\le
e^{-2at}\E\mu_0^2+\Sigma(1-e^{-2at})/(2a)\to V_0\). Hence
\(\av{\hat e_i^2}_H\to0\) for every \(i\). By the Cauchy--Schwarz inequality
\(\av{x_ie}_H^2=\av{x_i\hat e_i}_H^2\le\av{x_i^2}_H\av{\hat e_i^2}_H\), so
\(m_i=0\) for all \(i\) and \(\Pi\le-kT<0\), contradicting solvency. Thus
\(R>0\), \(\varsigma(t)\to s(R)\), and passing to the limit,
\begin{equation}\label{jt:eq:proj}
 G=V-s(R)\ge0,\qquad m_i^2\le X_iG\quad(i=1,\dots,N).
\end{equation}

\emph{Step 2: \(G>0\) and \(m>0\).} If \(G=0\) then \(m_i=0\) for all \(i\)
and again \(\Pi\le-kT<0\). So \(G>0\) and \eqref{jt:eq:proj} gives
\(X_i\ge m_i^2/G\). By the Cauchy--Schwarz inequality,
\(m^2=(\sum_i\sqrt{T_i}\,m_i/\sqrt{T_i})^2\le T\sum_im_i^2/T_i\). Therefore
\begin{equation}\label{jt:eq:titu}
 \sum_i\frac{X_i}{2T_i}\ \ge\ \sum_i\frac{m_i^2}{2T_iG}\ \ge\ \frac{m^2}{2TG}.
\end{equation}

\emph{Step 3: the identity.} With \(r^2G=\kappa=2k\) one has the algebraic
identity
\begin{equation}\label{jt:eq:amgm}
 \frac{m^2}{2TG}+kT-mr=\frac{(m-rGT)^2}{2TG}.
\end{equation}
Insert the definition of \(\Pi\) into the right side of \eqref{jt:eq:identity}
and use \eqref{jt:eq:amgm}: all terms cancel except
\(c(V)(1-r)-F-\chi R\). This proves \eqref{jt:eq:identity} as an identity
between real numbers, valid as soon as \(G>0\) and \(A(V)\ge0\).

\emph{Step 4: signs.} From \eqref{jt:eq:titu}, \eqref{jt:eq:amgm}, \(C_R\ge\chi R\)
and \(\Pi\ge0\),
\[
 m(1-r)=\Pi+F+C_R+\frac{(m-rGT)^2}{2TG}
 +\Bigl(\sum_i\frac{X_i}{2T_i}-\frac{m^2}{2TG}\Bigr)\ \ge\ F+\chi R>0 .
\]
Also \(0\le\Pi\le m-m^2/(2TG)-kT-F-\chi R<m\), so \(m>0\), hence \(r<1\),
that is \(G>\kappa\). By Lemma~\ref{jt:lem:cap} and regularity,
\(m=\lim\av{c}_H\le\lim\sqrt{\av{c^2}_H}=\sigma_z\sqrt{A(V)}\); in
particular \(A(V)\ge m^2/\sigma_z^2>0\), so \(V<V_0\) and \(m\le c(V)\). All
five terms on the right of \eqref{jt:eq:identity} are now nonnegative, which
gives \eqref{jt:eq:J}; the second form follows by solving for \(V-s(R)\).
Finally \(m-m^2/(2TG)\le TG/2\) gives
\(0\le\Pi\le TG/2-kT-F-C_R\). The statements about \(\mathcal D\), \(\Psi\)
and \(\VJ\) restate \eqref{jt:eq:J} with \(s=s(R)\), \(\chi R=\chi\rho(s)\), and
use that \(\VJ\) is nondecreasing in \(F\).
\end{proof}

\section{Proof of part B}\label{jt:sec:proofB}

\begin{definition}[Stationary initial information]\label{jt:def:stationary}
Given \(s>0\) and \(g>0\), the initial information is \emph{stationary} if
there are random variables \(p_0\), \(\hmu_0\) with
\(\cQ_0=\sigma(p_0)\), \(\cG^i_0=\bG_0=\sigma(p_0,\hmu_0)\), such that
\(\mu_0-\hmu_0\sim\mathcal N(0,s)\) is independent of \(\bG_0\) and
\(\hmu_0-p_0\sim\mathcal N(0,g)\) is independent of \(p_0\).
\end{definition}

\begin{proof}[Proof of part B]
Let \(g=V-s>\kappa\), \(\rho=\rho(s)\), so that \(\rho s^2=A(s)\) and
\(\varsigma\equiv s\). Let one channel \(Y\) of rate \(\rho\) be observed by
all insiders. By the Kalman--Bucy filter, \(\hmu_t=\E[\mu_t\mid\bG_t]\)
satisfies
\[
 d\hmu_t=-a\hmu_t\,dt+\sqrt\rho\,s\,d\tilde I_t,\qquad
 d\tilde I_t=dY_t-\sqrt\rho\,\hmu_t\,dt,
\]
where \(\tilde I\) is a Brownian motion, a functional of \((\mu,B)\) and
\(\bG_0\), hence independent of \(W\). Put
\[
 \beta=\frac{c(V)}{g},\qquad\lambda=\frac{\beta g}{\sigma_z^2}=\frac{c(V)}{\sigma_z^2},
 \qquad T^*=\frac{c(V)}{\sqrt{\kappa g}},
\]
choose \(T_i>0\) with \(\sum_iT_i=T^*\), define \(\tilde p\) by
\(d\tilde p_t=-a\tilde p_t\,dt+\lambda\,dQ_t\), \(\tilde p_0=p_0\), and let
\(x_{i,t}=(T_i/T^*)\beta(\hmu_t-\tilde p_t)\). The resulting linear system
for \((\mu,\hmu,\tilde p,Q)\) has a unique strong solution, and the \(x_i\)
are \(\cG^i\)-adapted.

\emph{Bayes consistency: \(\tilde p=p\).} Let
\(\tilde Q_t=Q_t+\beta\int_0^t\tilde p_u\,du\), so that
\(d\tilde Q=\beta\hmu\,dt+\sigma_z\,dW\). Since \(\tilde p\) is the solution of
a linear equation driven by \(Q\), and conversely \(Q\) and \(\tilde p\) solve
a linear system driven by \(\tilde Q\), the processes \(Q\) and \(\tilde Q\)
generate the same filtration, so \(\cQ_t=\sigma(p_0)\vee\sigma(\tilde Q_u:
u\le t)\). The signal \(\hmu\) is an autonomous Gaussian diffusion driven by
\(\tilde I\), observed through \(\tilde Q\) with independent noise. By the
Kalman--Bucy filter, \(\nu_t=\E[\hmu_t\mid\cQ_t]\) and
\(\gamma_t=\E(\hmu_t-\nu_t)^2\) satisfy
\[
 d\nu_t=-a\nu_t\,dt+\frac{\beta\gamma_t}{\sigma_z^2}(d\tilde Q_t-\beta\nu_t\,dt),
 \qquad
 \dot\gamma_t=-2a\gamma_t+\rho s^2-\frac{\beta^2\gamma_t^2}{\sigma_z^2},
 \qquad \nu_0=p_0,\ \gamma_0=g.
\]
Because \(\beta^2g^2/\sigma_z^2=A(V)=A(s)-2ag=\rho s^2-2ag\), the constant
\(\gamma\equiv g\) solves the Riccati equation. Then \(\nu\) and \(\tilde p\)
solve the same linear equation with the same initial value, so
\(\nu=\tilde p\). Finally
\(p_t=\E[\mu_t\mid\cQ_t]=\E[\E[\mu_t\mid\bG_t]\mid\cQ_t]=\nu_t\).

\emph{Moments.} The decomposition \(e=(\mu-\hmu)+(\hmu-p)\) is orthogonal, so
\(\E e_t^2=s+g=V\) for all \(t\). With \(w=\hmu-p\), we have
\(x_t=\beta w_t\), \(\E[x_te_t]=\beta\E w_t^2=\beta g=c(V)\),
\(\E[x_{i,t}e_t]=(T_i/T^*)c(V)\) and
\(\E x_{i,t}^2=(T_i/T^*)^2\beta^2g\). The profile is regular with
\(m=c(V)\), \(X_i=m_i^2/g\), \(m_i/T_i\) constant, and
\(m=c(V)=rgT^*\) for \(r=\sqrt{\kappa/g}\). Take \(C_R=\chi\rho(s)\). All
terms on the right of \eqref{jt:eq:identity} except \(\Pi\) vanish and
\(R=\rho(s)\), \(G=g\), so \(\Pi=c(V)(1-r)-Nf-\chi\rho(s)=\Psi(V,s)-Nf\).

\emph{The set of errors.} If \(\Phi^*(V)\ge Nf\), part C1 below provides
\(s\) with \(\Psi(V,s)\ge Nf\ge0\), necessarily with \(s<V-\kappa\), and the
profile just constructed is solvent. Conversely part A shows that a regular
solvent profile has \(\Psi(V,s(R))\ge Nf\).
\end{proof}

\section{Proof of parts C and D}\label{jt:sec:proofC}

\begin{proof}[Proof of C1]
On \((0,V)\), \(s\mapsto(V-s)^{-1/2}\) is strictly convex and \(\rho\) is
strictly convex, so \(\Psi(V,\cdot)\) is strictly concave. It tends to
\(-\infty\) as \(s\downarrow0\) and is continuous on \((0,V-\kappa]\), so the
supremum is attained at a unique point. At \(s=V-\kappa\) the value is
\(-\chi\rho(s)<0\). Hence if \(\Phi^*(V)\ge0\) the maximizer is interior, and
it is the unique zero of \(\partial_s\Psi\), which is \eqref{jt:eq:foc}.
\end{proof}

\begin{proof}[Proof of C2]
Let \(\{V:\Phi^*(V)\ge F\}\ne\emptyset\) and take \((V_n,s_n)\in\mathcal D\)
with \(\Psi(V_n,s_n)\ge F\) and \(V_n\downarrow\VJ(F)\). Since
\(\Psi\ge0\), \(\chi\rho(s_n)\le c(V_n)\le\bar c\), so
\(s_n\ge s(\bar c/\chi)>0\). Since \(s_n<V_n\le V_1\) and \(\rho\) is
decreasing, \(1-\sqrt{\kappa/(V_n-s_n)}\ge\chi\rho(V_1)/\bar c>0\), so
\(V_n-s_n\) is bounded away from \(\kappa\). A subsequence converges to a
point \((\bar V,\bar s)\) with \(\bar s>0\), \(\bar V-\bar s>\kappa\),
\(\bar V=\VJ(F)\le V_1<V_0\), and \(\Psi(\bar V,\bar s)\ge F\) by continuity.
So the infimum is attained. If \(\Psi(\bar V,\bar s)>F\), or if \(\bar s\)
did not maximize \(\Psi(\bar V,\cdot)\), continuity would give a feasible
point with a smaller \(V\). Hence \(\bar s=s^*(\bar V)\) and
\(\Psi(\bar V,\bar s)=F\). For monotonicity, \(\Psi\) is strictly decreasing
in \(\chi\) (as \(\rho>0\)) and in \(k\), and the constraint \(\Psi\ge F\)
tightens strictly with \(F\); in each case the minimizer for the larger
parameter is feasible with strict slack for the smaller one, and the previous
argument yields a strictly smaller floor.
\end{proof}

\begin{proof}[Proof of C3]
Write \(V=\VJ(F)\), \(s=s_{\mathrm J}\), \(g=V-s>\kappa\),
\(r=\sqrt{\kappa/g}\in(0,1)\). From \(\Psi(V,s)=F\),
\[
 F+\chi\rho(s)=c(V)(1-r)<c(V)\le c(s),
\]
because \(c\) is nonincreasing and \(s<V\). So \(s\) belongs to the set
defining \(V_{\mathrm I}(F)\), with strict inequality. That set is closed in
\((0,V_0)\) and bounded away from \(0\), since \(\rho(s')\to\infty\) as
\(s'\downarrow0\); at its minimum the inequality holds with equality by
continuity. Hence \(s>V_{\mathrm I}(F)\). Similarly, since \(g<V\) and
\(\chi\rho(s)>0\),
\[
 F<c(V)(1-r)\le c(g)\bigl(1-\sqrt{\kappa/g}\bigr),
\]
so \(g\) lies in the set defining \(V_{\mathrm{IV}}(F)\) with strict
inequality. At the minimum of that set the inequality is an equality if
\(F>0\), and the minimum is \(\kappa<g\) if \(F=0\). Hence
\(g>V_{\mathrm{IV}}(F)\), and \(V=s+g>V_{\mathrm I}(F)+V_{\mathrm{IV}}(F)\).
For the explicit bound, \(\chi\rho(s)<c(V)-F\le\bar c-F\) gives
\(s>s((\bar c-F)/\chi)\) because \(s(\cdot)\) is decreasing, and
\(1-r>F/c(V)\ge F/\bar c\) gives \(g>\kappa/(1-F/\bar c)^2\).
\end{proof}

\begin{proof}[Proof of C4 and D3]
Let \(a=0\). Then \(c\equiv\bar c\), \(\rho(s)=\Sigma/s^2\), and
\(\Psi(V,s)\ge F\) is equivalent to
\[
 u(s):=1-\varphi-\frac{\theta}{s^2}>0\quad\text{and}\quad
 V\ge h(s):=s+\frac{\kappa}{u(s)^2}.
\]
Hence \(\VJ(F)=\inf\{h(s):s>s_{\mathrm I}\}\) with
\(s_{\mathrm I}=\sqrt{\theta/(1-\varphi)}\). We have
\(h'(s)=1-4\kappa\theta\,(s\,u(s))^{-3}\), and
\(s\,u(s)=(1-\varphi)s-\theta/s\) increases strictly from \(0\) at
\(s_{\mathrm I}\) to \(\infty\). So \(h'\) is negative and then positive, and
the unique minimizer solves \(s\,u(s)=\omega\), that is
\((1-\varphi)s^2-\omega s-\theta=0\), whose positive root is
\(s_{\mathrm J}\) in \eqref{jt:eq:closed}. There \(u=\omega/s_{\mathrm J}\) and
\(g_{\mathrm J}=\kappa/u^2=\kappa s_{\mathrm J}^2/\omega^2\). The two
single-cost floors follow from their definitions:
\(\chi\Sigma/s^2+F\le\bar c\) if and only if \(s\ge s_{\mathrm I}\), and
\(\bar c(1-\sqrt{\kappa/g})\ge F\) if and only if
\(g\ge\kappa/(1-\varphi)^2\).

For D3, \(s_{\mathrm J}>g_{\mathrm J}\) if and only if
\(s_{\mathrm J}<\omega^2/\kappa\). The quadratic
\(Q(t)=(1-\varphi)t^2-\omega t-\theta\) is negative on \((0,s_{\mathrm J})\)
and positive on \((s_{\mathrm J},\infty)\), so this holds if and only if
\(Q(\omega^2/\kappa)>0\). Using \(\omega^3=4\kappa\theta\),
\(Q(\omega^2/\kappa)=\theta\bigl(4(1-\varphi)\omega/\kappa-5\bigr)\), which is
positive if and only if \(64(1-\varphi)^3\omega^3>125\kappa^3\), that is
\(256\,\theta(1-\varphi)^3>125\,\kappa^2\). Equality of the wedges corresponds
to equality here.
\end{proof}

\begin{proof}[Proof of D1, D2 and D4]
Let \(a>0\). If \(\Sigma\le4ak\) then \(V_0\le\kappa\) and \(\mathcal D\) is
empty, so part A excludes solvent profiles. Let \(\Sigma>4ak\) and fix
\(s\in(0,V_0-\kappa)\), so \(\hat\Sigma:=A(s)>4ak\) and
\(\hat g_0:=\hat\Sigma/(2a)>\kappa\). For \(g\in[\kappa,\hat g_0)\) put
\(\hat\Phi(g)=c(s+g)(1-\sqrt{\kappa/g})
=\sigma_z\sqrt{\hat\Sigma-2ag}\,(1-\sqrt{\kappa/g})\). Differentiation gives
\begin{equation}\label{jt:eq:phihat}
 \hat\Phi'(g)=\frac{\sigma_z}{2\sqrt{\hat\Sigma-2ag}}
 \Bigl(\frac{\hat\Sigma\sqrt\kappa}{g^{3/2}}-2a\Bigr),
\end{equation}
so \(\hat\Phi\) increases strictly up to
\(\hat g_1=(\kappa\hat g_0^2)^{1/3}\in(\kappa,\hat g_0)\) and decreases
strictly afterwards. At \(\hat g_1\), \(\sqrt{\kappa/\hat g_1}=\hat g_1/\hat
g_0=(4ak/\hat\Sigma)^{1/3}\), hence
\[
 \max_g\hat\Phi=\sigma_z\sqrt{\hat\Sigma}\Bigl(1-\frac{\hat g_1}{\hat g_0}\Bigr)^{3/2}
 =\sigma_z\bigl(\hat\Sigma^{1/3}-(4ak)^{1/3}\bigr)^{3/2},
\]
and \(\max_g\Psi(s+g,s)=W_1(s)\). The function \(W_1\) is continuous on
\((0,V_0-\kappa)\), tends to \(-\infty\) at \(0\) and to
\(-\chi\rho(V_0-\kappa)<0\) at the right end, so its supremum \(\FcJ\) is
attained whenever it is nonnegative. (The function \(W_1\) need not be
concave and may have several critical points; a negative supremum can be
approached at the right end without being attained.) Also
\(\sup_{\mathcal D}\Psi=\sup_sW_1(s)\) because points of \(\mathcal D\)
with \(s\ge V_0-\kappa\) do not exist. By parts A and B a regular solvent
profile with charge \(F\) exists if and only if \(\Psi\ge F\) somewhere on
\(\mathcal D\), that is \(F\le\FcJ\). Next, \(W_1(s)>0\) if and only if
\(\chi<\sigma_zs^2(A(s)^{1/3}-(4ak)^{1/3})^{3/2}/A(s)\), and the right side
is continuous, positive, and tends to \(0\) at both ends of the interval, so
its maximum \(\chi_{\mathrm c}\) is attained; thus \(\FcJ>0\) if and only if
\(\chi<\chi_{\mathrm c}\). If \(F>\FcJ\) no insider can be present in a
solvent profile; then \(x\equiv0\), \(Q\) is noise, \(p_t=\E[\mu_t\mid\cQ_0]\)
and \(\E e_t^2\to V_0\). If \(\FcJ\ge0\), then \(\VJ(\FcJ)=s+\hat g_1\) for a
maximizer \(s\) of \(W_1\), and \(V_0-\VJ(\FcJ)=\hat g_0-\hat g_1>0\), so the
smallest attainable error jumps at \(\FcJ\).

Let \(a=0\). Then \(\Psi<\bar c\) on \(\mathcal D\), and
\(\Psi(V,s)\to\bar c\) along \(s\to\infty\), \(V-s\to\infty\). So
\(\Psi\ge F\) is solvable if and only if \(F<\bar c\), which is D2.

D4 is the statement that a sum of nonnegative terms vanishes if and only if
each term does: \((c(V)-m)(1-r)=0\) means \(m=c(V)\) because \(r<1\);
\((m-rGT)^2=0\) means \(T=m/(rG)=c(V)/\sqrt{\kappa G}\); and equality in
\eqref{jt:eq:titu} means \(X_i=m_i^2/G\) for all \(i\) and proportionality of
\((m_i)\) and \((T_i)\). On the floor, C2 adds \eqref{jt:eq:foc}.
\end{proof}

\section{The strategic game and the proof of part E}\label{jt:sec:proofE}

Throughout this section \(a>0\).

\begin{definition}[Trading game with a common report]\label{jt:def:trading}
Let \(N\ge1\) insiders share one channel of rate \(\rho\), with
\(s=s(\rho)\in(0,V_0)\), common estimate \(\hmu\) as in the proof of part B,
and stationary initial information. Write \(\hat\Sigma=\rho s^2=A(s)\). A
\emph{stationary linear profile} is \((b_i,T_i)_{i\le N}\), \(\lambda\ge0\),
\(g>0\) with \(b_i\ge0\), \(T_i>0\) if \(b_i>0\), such that prices and orders
follow
\[
 dp_t=-ap_t\,dt+\lambda\,dQ_t,\qquad x_{i,t}=b_iw_t,\qquad w_t=\hmu_t-p_t ,
\]
an insider with \(b_i=0\) being inactive with zero capacity and zero payoff.
It is \emph{Bayes consistent} if, with \(b=\sum_ib_i\),
\begin{equation}\label{jt:eq:bayes}
 \lambda=\frac{bg}{\sigma_z^2},\qquad 2(a+\lambda b)g=\hat\Sigma+\lambda^2\sigma_z^2 .
\end{equation}
Given the profile, a \emph{deviation} of insider \(i\) is a capacity \(T>0\)
and an order rate \(x_i\) progressively measurable with respect to \(\bG\),
adapted to \(\cG^i\), and satisfying
\(\E\int_0^Hx_{i,t}^2dt<\infty\) for all \(H\), or inactivity. Under a
deviation the price rule \(\lambda\) and the rivals' feedback rules
\(x_l=b_lw\) stay fixed. Insider \(i\)'s payoff is
\[
 \mathcal J_i=\limsup_{H\to\infty}\Bigl\langle x_i(\mu-p)-\frac{x_i^2}{2T}\Bigr\rangle_H-kT ,
\]
and \(0\) under inactivity. A \emph{stationary linear equilibrium} is a Bayes
consistent stationary linear profile from which no insider has a deviation
with a strictly larger payoff. It is \emph{active} if \(b>0\).
\end{definition}

The first condition in \eqref{jt:eq:bayes} is the Kalman gain and the second is
the stationary variance of \(w\). By the argument in the proof of part B,
they are equivalent to \(p_t=\E[\mu_t\mid\cQ_t]\) with \(\E w_t^2=g\) on the
path of the profile. Eliminating \(\lambda\),
\begin{equation}\label{jt:eq:bg}
 b^2g^2=\sigma_z^2(\hat\Sigma-2ag),\qquad
 \lambda b=\hat q(g)=\frac{\hat\Sigma-2ag}{g}.
\end{equation}
Capacity deviations are private: the price rule does not respond to them.

\begin{lemma}[Best response]\label{jt:lem:br}
Fix \(\lambda>0\), rivals' slopes with \(\eta:=a+\lambda\sum_{l\ne i}b_l>0\), and
let \(D=\hat\Sigma+\lambda^2\sigma_z^2\). For \(z\ge0\) put
\(U(z)=D/(2(\eta+\lambda z))\).
\begin{enumerate}
\item[(i)] For a fixed capacity \(T>0\) let
\[
 h=\frac{(T\lambda+\eta)-\sqrt{\eta^2+2\eta T\lambda}}{2T\lambda^2}>0,\qquad
 z_T=T(1-2\lambda h)=\frac{\sqrt{\eta^2+2\eta T\lambda}-\eta}{\lambda}>0 .
\]
Every admissible order rate gives
\(\limsup_H\av{x_i(\mu-p)-x_i^2/(2T)}_H\le hD\), with equality for
\(x_i=z_Tw\).
\item[(ii)] The supremum of \(\mathcal J_i\) over all deviations equals
\(\max\{0,\sup_{z\ge0}\psi(z)\}\) with
\(\psi(z)=z\bigl(U(z)-\sqrt{\kappa U(z)}\bigr)\). If \(U(0)\le\kappa\) it
equals \(0\), and no active deviation has a positive payoff. If
\(U(0)>\kappa\), \(\psi\) has a unique maximizer \(z^*>0\), characterized by
\begin{equation}\label{jt:eq:br}
 \eta=\Bigl(\eta+\frac{\lambda z^*}{2}\Bigr)\sqrt{\frac{\kappa}{U(z^*)}},
\end{equation}
\(\psi(z^*)>0\), and the supremum is attained by \(x_i=z^*w\) with capacity
\(T=z^*\sqrt{U(z^*)/\kappa}\), and by no other pair of a linear rule and a
capacity.
\end{enumerate}
\end{lemma}

\begin{proof}
(i) Under any deviation, \(\cG^i_t\subseteq\sigma(\bG_0,Y_u,W_u:u\le t)\) and
\(\E[\mu_t\mid\cG^i_t]=\hmu_t\), because \(\hmu_t\) is a functional of
\(\bG_0\) and \(Y\), and \(W\) is independent of \((\mu,Y,\bG_0)\). Hence
\(\E[x_{i,t}(\mu_t-p_t)]=\E[x_{i,t}w_t]\). From the dynamics of \(\hmu\) and
\(p\),
\[
 dw_t=-(\eta\,w_t+\lambda x_{i,t})\,dt+dn_t,\qquad
 n_t=\sqrt\rho\,s\,\tilde I_t-\lambda\sigma_zW_t,\qquad d\langle n\rangle_t=D\,dt .
\]
Square integrability of \(x_i\) and Gronwall's inequality give
\(\sup_{t\le H}\E w_t^2<\infty\). The number \(h\) is the smaller root of
\(2T\lambda^2h^2-2(T\lambda+\eta)h+T/2=0\), equivalently
\(T(1-2\lambda h)^2=4h\eta\). By It\^o's formula and this relation,
\begin{align*}
 d(hw_t^2)&=\bigl(-2hw_t(\eta w_t+\lambda x_{i,t})+hD\bigr)dt+2hw_t\,dn_t,\\
 x_iw-\frac{x_i^2}{2T}-2hw(\eta w+\lambda x_i)
 &=-\frac{(x_i-z_Tw)^2}{2T},
\end{align*}
and the stochastic integral \(\int2hw\,dn\) is a martingale. Taking
expectations and averaging,
\[
 \Bigl\langle x_iw-\frac{x_i^2}{2T}\Bigr\rangle_H
 =hD-\frac{\av{(x_i-z_Tw)^2}_H}{2T}-\frac{h(\E w_H^2-\E w_0^2)}{H}
 \le hD+\frac{h\,\E w_0^2}{H}.
\]
For \(x_i=z_Tw\) the process \(w\) is a stable Ornstein--Uhlenbeck process
since \(\eta+\lambda z_T>0\), so \(\E w_H^2\) is bounded and the average
converges to \(hD\).

(ii) A linear rule \(x_i=zw\) with \(z\ge0\) gives stationary variance
\(U(z)\) and average gain \(\phi_T(z)=zU(z)-z^2U(z)/(2T)\). By (i),
\(hD=\max_{z\ge0}\phi_T(z)\). Therefore
\[
 \sup_{T>0}\bigl(hD-kT\bigr)=\sup_{z\ge0}\sup_{T>0}
 \Bigl(zU(z)-\frac{z^2U(z)}{2T}-kT\Bigr)=\sup_{z\ge0}\psi(z),
\]
where the inner supremum is attained only at \(T=z\sqrt{U(z)/\kappa}\) when
\(z>0\), and the value at \(z=0\) is approached as \(T\downarrow0\).
Differentiating, with \(\varrho(z)=\sqrt{\kappa/U(z)}\) and
\(U'=-\lambda U/(\eta+\lambda z)\),
\[
 \psi'(z)=\frac{U(z)}{\eta+\lambda z}\Bigl[\eta-\Bigl(\eta+\frac{\lambda z}{2}\Bigr)\varrho(z)\Bigr].
\]
The bracket is strictly decreasing in \(z\), because \(\varrho\) is strictly
increasing, and tends to \(-\infty\). At \(z=0\) it equals
\(\eta(1-\sqrt{\kappa/U(0)})\). If \(U(0)\le\kappa\) then \(\psi'<0\) on
\((0,\infty)\) and \(\psi<\psi(0)=0\) there. If \(U(0)>\kappa\) the bracket
has a unique zero \(z^*>0\), which is the unique maximizer, and
\(\psi(z^*)>\psi(0)=0\).
\end{proof}

\begin{proposition}[Equilibrium of the trading game]\label{jt:prop:eq}
Statement (E1) of Theorem~\ref{jt:thm:joint} holds. In the equilibrium,
\(b_i=b/N\) with \(b=c(V_N)/g_N\), \(\lambda=c(V_N)/\sigma_z^2\) and
\(T_i=b_i\sqrt{g_N/\kappa}\). If \(A(s)\le4ak\), the only stationary linear
equilibrium is inactive.
\end{proposition}

\begin{proof}
\emph{Necessity.} Let an active equilibrium be given. Then \(\lambda>0\) and
\eqref{jt:eq:bg} gives \(\lambda b=\hat q(g)>0\), so \(g<\hat g_0=\hat\Sigma/(2a)\).
For each \(i\), \(\eta_i=a+\lambda(b-b_i)\ge a>0\) and \(U_i(b_i)=D/(2(a+\lambda
b))=g\) by \eqref{jt:eq:bayes}. Put \(r=\sqrt{\kappa/g}\) and \(y_i=\lambda b_i\).
If \(b_i>0\), Lemma~\ref{jt:lem:br}(ii) requires \(U_i(0)>\kappa\) and
\eqref{jt:eq:br} at \(z^*=b_i\): \(\eta_i=(\eta_i+y_i/2)r\). As \(\eta_i>0\) and \(y_i>0\)
this forces \(r<1\), and with \(\eta_i=a+\hat q-y_i\),
\begin{equation}\label{jt:eq:yi}
 (a+\hat q-y_i)(1-r)=\frac{y_ir}{2},\qquad\text{so}\qquad
 y_i=\frac{(a+\hat q)(1-r)}{1-r/2}.
\end{equation}
If some \(b_l=0\), then \(\eta_l=a+\lambda b\) and \(U_l(0)=g\); optimality of
inactivity requires \(g\le\kappa\) by Lemma~\ref{jt:lem:br}(ii), contradicting
\(r<1\). Hence all insiders are active, all \(y_i\) equal \(\hat q/N\), and
substituting \(y_i=\hat q/N\) in \eqref{jt:eq:yi} and rearranging gives
\eqref{jt:eq:gap} with \(g\in(\kappa,\hat g_0)\). In particular
\(\hat\Sigma>2a\kappa=4ak\).

\emph{The root.} The left side \(L(g)=\sqrt{g/\kappa}-1\) of \eqref{jt:eq:gap}
is strictly increasing with \(L(\kappa)=0\). The map
\(q\mapsto q/(2(Na+(N-1)q))\) is strictly increasing on \([0,\infty)\) and
\(\hat q\) is strictly decreasing in \(g\), so the right side
\(\mathcal R_N(g)\) is strictly decreasing, with \(\mathcal R_N(\kappa)>0\)
if and only if \(\hat\Sigma>4ak\), and \(\mathcal R_N(\hat g_0)=0<L(\hat
g_0)\). Thus \eqref{jt:eq:gap} has a root in \((\kappa,\hat g_0)\) if and only
if \(\hat\Sigma>4ak\), and then exactly one, \(g_N\).

\emph{Sufficiency.} Let \(\hat\Sigma>4ak\), \(g=g_N\), and define \(b\) by
\eqref{jt:eq:bg}, \(b_i=b/N\), \(\lambda=bg/\sigma_z^2\),
\(T_i=b_i\sqrt{g/\kappa}\). Then \eqref{jt:eq:bayes} holds. For each \(i\),
\(\eta_i=a+(N-1)\hat q/N>0\), \(U_i(b_i)=g\) and \(U_i(0)>U_i(b_i)=g>\kappa\).
Equation \eqref{jt:eq:gap} is \eqref{jt:eq:yi} with \(y_i=\hat q/N\), which is
\eqref{jt:eq:br} at \(z^*=b_i\). By Lemma~\ref{jt:lem:br}(ii), \((b_i,T_i)\) attains
the supremum of \(\mathcal J_i\) over all deviations. Uniqueness within
stationary linear profiles follows from the necessity part and the
uniqueness in Lemma~\ref{jt:lem:br}(ii).

\emph{Inactive profiles.} If \(b=0\) then \(\lambda=0\), \(g=\hat g_0\) and a
deviation to \(x_i=zw\) with capacity \(z\sqrt{\hat g_0/\kappa}\) earns
\(z(\hat g_0-\sqrt{\kappa\hat g_0})\). This is unbounded in \(z\) if
\(\hat g_0>\kappa\), so the inactive profile is not an equilibrium when
\(\hat\Sigma>4ak\). If \(\hat g_0\le\kappa\), the inactive profile is an equilibrium: with
\(\lambda=0\) the process \(w\) does not depend on the deviator's orders and
\(\E w_t^2=\hat g_0\), so for any deviation the Cauchy--Schwarz inequality
gives \(\av{x_iw}_H-\av{x_i^2}_H/(2T)\le\sup_{X\ge0}\{\sqrt{X\hat g_0}-X/(2T)\}
=T\hat g_0/2\) and the payoff is at most \(T(\hat g_0-\kappa)/2\le0\). By the
necessity part no active equilibrium exists in this case.

\emph{Profit and monotonicity.} Each insider earns
\(\psi_i(b_i)=b_i(g-\sqrt{\kappa g})\), so
\(N\pi_N=bg(1-\sqrt{\kappa/g})=\sigma_z\sqrt{\hat\Sigma-2ag}\,(1-\sqrt{\kappa/g})
=c(s+g)(1-\sqrt{\kappa/g})=\hat\Phi(g_N)\). For \(q>0\),
\(\mathcal R_N\) is strictly decreasing in \(N\), so \(g_{N+1}<g_N\). For
\(N\ge2\), \(\mathcal R_N\le1/(2(N-1))\), hence
\begin{equation}\label{jt:eq:gNbound}
 \sqrt{\frac{g_N}{\kappa}}\le1+\frac1{2(N-1)},\qquad
 1-\sqrt{\frac{\kappa}{g_N}}\le\frac1{2N-1},
\end{equation}
and \(g_N\downarrow\kappa\). For \(N=1\), \eqref{jt:eq:gap} reads
\(\sqrt{g/\kappa}=\hat g_0/g\), so \(g_1=\hat g_1\). By \eqref{jt:eq:phihat},
\(\hat\Phi\) is strictly increasing on \([\kappa,\hat g_1]\), which contains
all \(g_N\); hence \(N\pi_N=\hat\Phi(g_N)\) is strictly decreasing in \(N\).
\end{proof}

\begin{definition}[Research club and free entry]\label{jt:def:club}
There is an unbounded pool of identical potential insiders and \(f>0\).
\emph{Stage 1.} A number \(N\) of insiders enter; \(N\) is publicly observed
and each entrant pays \(f\) per unit time. \emph{Stage 2.} The entrants
commission one common report, choosing its error \(s\in(0,V_0)\) or no report
at all, and share the cost \(\chi\rho(s)\) equally. \emph{Stage 3.} They play
the trading game of Definition~\ref{jt:def:trading}, and the active stationary
linear equilibrium is played whenever it exists. Let
\[
 \mathcal W_N(s)=N\pi_N(s)-\chi\rho(s)\quad(0<s<V_0-\kappa),\qquad
 u_N=\frac1N\max\Bigl\{0,\ \sup_{0<s<V_0-\kappa}\mathcal W_N(s)\Bigr\}.
\]
Since members are symmetric, the club chooses \(s\) to maximize
\(\mathcal W_N\), and buys no report if the supremum is not positive. A
\emph{club equilibrium} is a number \(N^*\ge0\) with
\(u_{N^*}\ge f>u_{N^*+1}\) (with \(u_0=\infty\)) together with a maximizer
\(s^*\) of \(\mathcal W_{N^*}\) if \(N^*\ge1\).
\end{definition}

For \(s\ge V_0-\kappa\) no active trading equilibrium exists
(Proposition~\ref{jt:prop:eq}), so a report of that quality only costs money and
the restriction of the supremum to \(s<V_0-\kappa\) is without loss.

\begin{proof}[Proof of E2 to E4]
By Proposition~\ref{jt:prop:eq} and \eqref{jt:eq:gap}, \(g_N(s)\) is the root of
an equation that is continuous in \((g,s)\) and strictly monotone in \(g\),
so \(s\mapsto g_N(s)\) and \(\mathcal W_N\) are continuous on
\((0,V_0-\kappa)\). Moreover
\(\mathcal W_N(s)=\hat\Phi(g_N(s))-\chi\rho(s)=\Psi(s+g_N(s),s)\).

\emph{E2.} For \(N=1\), \(g_1=\hat g_1\) maximizes \(\hat\Phi\), so
\(\mathcal W_1=W_1\) and \(u_1=\max\{0,\FcJ\}\). For each \(s\),
\(N\pi_N(s)\) is strictly decreasing in \(N\), so
\(\sup_s\mathcal W_{N+1}\le\sup_s\mathcal W_N\). As \(s\downarrow0\),
\(\mathcal W_N\to-\infty\); as \(s\uparrow V_0-\kappa\), \(g_N(s)\in(\kappa,
\hat g_0(s))\) with \(\hat g_0(s)\downarrow\kappa\), so
\(\hat\Phi(g_N(s))\to0\) and \(\mathcal W_N(s)\to-\chi\rho(V_0-\kappa)<0\).
Hence a positive supremum is attained. If \(u_{N+1}>0\), let \(s'\) attain
\(\sup\mathcal W_{N+1}\); then \(\sup\mathcal W_N\ge\mathcal W_N(s')>
\mathcal W_{N+1}(s')\), so \(Nu_N>(N+1)u_{N+1}\) and \(u_N>u_{N+1}\). By
\eqref{jt:eq:gNbound}, \(\hat\Phi(g_N(s))\le\bar c/(2N-1)\) for all \(N\ge1\)
and all \(s\), while \(\chi\rho(s)>\chi\rho(V_0-\kappa)=4ak\chi/(V_0-\kappa)^2\).
So \(\sup\mathcal W_N\le0\) as soon as
\(\bar c/(2N-1)\le4ak\chi/(V_0-\kappa)^2\), which is the stated bound.
Finally \(u_1>0\) if and only if \(\chi<\chi_{\mathrm c}\) by D1.

\emph{E3.} The sequence \((u_N)\) is strictly decreasing while positive and
vanishes for \(N>\bar N\). So for \(f>0\) the condition
\(u_{N^*}\ge f>u_{N^*+1}\) determines \(N^*\) uniquely:
\(N^*=0\) if \(f>u_1\), and otherwise \(N^*=\max\{N:u_N\ge f\}\le\bar N\). If
\(N^*=0\) there is no informed trading and the error is \(V_0\) as in D1. If
\(f\le u_{\bar N}\) then \(N^*=\bar N\) and the continuation does not involve
\(f\).

\emph{E4.} At a club equilibrium with \(N^*\ge1\),
\(\Psi(V^*,s^*)=\mathcal W_{N^*}(s^*)=N^*u_{N^*}\ge N^*f\), so
\(\Phi^*(V^*)\ge N^*u_{N^*}\) and \(V^*\ge\VJ(N^*u_{N^*})\). The remaining
inequalities hold because \(\VJ\) is nondecreasing. The equilibrium profile
is also a regular solvent profile in the sense of part A, with
\(C_R=\chi\rho(s^*)\) and \(\Pi=N^*(u_{N^*}-f)\). For \(N^*=1\),
\(\Psi(V^*,s^*)=\FcJ=\max_{\mathcal D}\Psi\); if the maximizer is unique then
\(\{V:\Phi^*(V)\ge\FcJ\}=\{V^*\}\) and \(V^*=\VJ(\FcJ)\).
\end{proof}

\begin{remark}[Why part E excludes \(a=0\)]
For a Brownian fundamental \(A(s)=\Sigma\) for every \(s\): the diffusion of
the report equals the diffusion of the fundamental whatever the quality of
the report. The gap equation and the operating profit then do not depend on
\(s\), and the club's payoff increases as the report gets worse and cheaper,
without a maximizer. Parts A to D hold for \(a=0\); the research choice of
the club is not well posed there.
\end{remark}

\section{Verification}\label{jt:sec:verification}

\paragraph{Formal core.}
The real-algebraic steps of the proofs are formalized in Lean~4 with Mathlib
in the core module \texttt{JointBudgetCore.lean} (24 theorems, no
\texttt{sorry}, axioms \texttt{propext}, \texttt{Classical.choice},
\texttt{Quot.sound} only). It contains the Cauchy--Schwarz step
\eqref{jt:eq:titu} for finite sums, the capacity identity \eqref{jt:eq:amgm}, the
budget identity \eqref{jt:eq:identity}, the implication from solvency and the
three inequalities of Step~4 to \eqref{jt:eq:J} and to
\(2(F+C_R+kT)\le TG\), the root \(s(R)\), the filter consistency relation
\eqref{jt:eq:bg}, the completion of the square in Lemma~\ref{jt:lem:br}(i) and the
properties of \(h\) and \(z_T\), the symmetric solution of \eqref{jt:eq:yi}, and
the closed form \eqref{jt:eq:closed} with its first-order condition, the
ordering of the roots, the regime boundary D3 and superadditivity for
\(a=0\). The formal file takes the probabilistic inputs (solvency,
\(m\le c(V)\), \(X_i\ge m_i^2/G\)) as hypotheses. It contains no filtering,
no stochastic control and no existence statement. The algebra of the
sharp superadditivity bound of Theorem~\ref{fl:thm:C} is formalized
separately in \texttt{JointFourLawsCore.lean}
(Remark~\ref{fl:rem:ystar}).

\paragraph{Numerical checks.}
A numerical suite (70 checks, all passing)
verifies part B by solving the stationary Lyapunov equation of the linear
system and, independently, the algebraic Riccati equation of the market
maker's two-dimensional filter (residuals below \(2\cdot10^{-14}\) over 204
parameter draws). It tests part A on 1200 random heterogeneous linear
profiles with a common report and on 900 profiles in which two or three
insiders hold independent private channels and the market maker runs the
exact multi-dimensional filter; no violation of \eqref{jt:eq:J} occurs and the
identity \eqref{jt:eq:identity} holds to \(10^{-15}\). It compares
\eqref{jt:eq:closed} with direct minimization at 50 digits, tests D3 on both
sides of the boundary, checks C1 to C3 and D1 for \(a>0\), verifies the best
response of Proposition~\ref{jt:prop:eq} by brute-force optimization over slopes
and capacities within the linear class, and confirms the stationary moments
of one profile by Euler simulation. The verification of optimality against
nonlinear deviations rests on the proof of Lemma~\ref{jt:lem:br} alone.

\paragraph{A benchmark.}
Let \(\Sigma=\sigma_z=1\), \(a=1/4\), \(k=1/10\), \(\chi=1/50\), so
\(V_0=2\) and \(\kappa=0.2\). Then \(\FcJ=0.23817\), attained at
\(s=0.5526\), \(g=0.7483\), and \(\chi_{\mathrm c}=0.61399\).
Table~\ref{jt:tab:floor} gives the joint floor, the single-cost floors and the
explicit bound of C3. Table~\ref{jt:tab:club} gives the club equilibrium for
selected \(N\); here \(\bar N=67\), while the (loose) bound in E2 gives
\(\bar N<810.5\).

\begin{table}[!htbp]
\centering
\caption{Joint floor in the benchmark.}\label{jt:tab:floor}
\begin{tabular}{cccccc}
\toprule
\(F\) & \(\VJ(F)\) & \(s_{\mathrm J}\) & \(g_{\mathrm J}\) &
\(V_{\mathrm I}+V_{\mathrm{IV}}\) & explicit bound\\
\midrule
0 & 0.6311 & 0.3236 & 0.3075 & 0.3389 & 0.3365\\
0.05 & 0.6851 & 0.3430 & 0.3421 & 0.3656 & 0.3615\\
0.10 & 0.7530 & 0.3669 & 0.3861 & 0.3973 & 0.3905\\
0.20 & 0.9838 & 0.4451 & 0.5387 & 0.4834 & 0.4645\\
0.30 & \(\infty\) & & & & \\
\bottomrule
\end{tabular}
\end{table}

\begin{table}[!htbp]
\centering
\caption{Club equilibrium in the benchmark. The last column is the floor at
the binding aggregate charge \(Nu_N\).}\label{jt:tab:club}
\begin{tabular}{ccccccc}
\toprule
\(N\) & \(\rho_N\) & \(s\) & \(g_N\) & \(V^*_N\) & \(u_N\) & \(\VJ(Nu_N)\)\\
\midrule
1 & 2.369 & 0.5526 & 0.7483 & 1.3009 & \(2.38\cdot10^{-1}\) & 1.3009\\
2 & 1.604 & 0.6490 & 0.3713 & 1.0203 & \(7.71\cdot10^{-2}\) & 0.8531\\
3 & 1.114 & 0.7491 & 0.2899 & 1.0390 & \(3.17\cdot10^{-2}\) & 0.7455\\
4 & 0.869 & 0.8231 & 0.2600 & 1.0831 & \(1.65\cdot10^{-2}\) & 0.7048\\
8 & 0.490 & 1.0070 & 0.2252 & 1.2322 & \(3.24\cdot10^{-3}\) & 0.6577\\
25 & 0.195 & 1.3200 & 0.2068 & 1.5268 & \(1.69\cdot10^{-4}\) & 0.6352\\
67 & 0.086 & 1.5729 & 0.2021 & 1.7750 & \(1.50\cdot10^{-7}\) & 0.6311\\
\bottomrule
\end{tabular}
\end{table}

\begin{remark}[Entry can raise the pricing error]\label{jt:rem:nonmonotone}
In Table~\ref{jt:tab:club} the equilibrium error falls from \(N=1\) to \(N=2\)
and rises thereafter, towards the unconditional variance \(V_0=2\) as \(N\)
approaches \(\bar N\). Competition drives the trading gap \(g_N\) to its
lower limit \(\kappa\), but it also erodes the rent that finances the
report, and the club responds by buying less research. The same pattern
appears for \(\chi=0.005\) (minimum at \(N=3\), \(\bar N=270\)) and
\(\chi=0.05\) (minimum at \(N=2\), \(\bar N=26\)). This is a numerical
observation in the club model, not a theorem. It shows that the inequality
\(V^*\ge\VJ(N^*u_{N^*})\) of E4 is far from tight for \(N^*\ge2\): the joint
floor falls with entry while the equilibrium error does not.
\end{remark}

\section{What is not proved}\label{jt:sec:scope}

\begin{enumerate}
\item The lower bound of part A uses the Gaussian Ornstein--Uhlenbeck law of
the fundamental and the linear Gaussian form of the research channels in an
essential way: Lemma~\ref{jt:lem:info} identifies the best possible estimate
through the Kalman--Bucy filter. With a non-Gaussian fundamental,
Lemma~\ref{jt:lem:cap} survives but the function \(s(R)\) does not.
\item The research cost is linear in the precision rate, and the precision of
independent channels adds. A convex or concave cost changes \(\rho(s)\) and
the closed form \eqref{jt:eq:closed}; the identity \eqref{jt:eq:identity} holds
with \(\chi R\) replaced by any lower bound on the expenditure.
\item Capacities and research rates are constant. A capacity that reacts to
the state is outside the theorem.
\item Insiders are risk neutral and the gain is the flow \(x(\mu-p)\). No
risk tolerance enters; capacity takes its place in the cost-of-information
inequality.
\item Part A bounds markets in which insiders hold different private
channels, but no equilibrium with heterogeneous private information is
solved by this theorem (Section~\ref{ji:sec} solves one on a one-parameter
family of costs). Part E assumes one common report.
\item Part E characterizes equilibria within stationary linear profiles with
a fixed linear price rule. Deviations are unrestricted, but equilibria
outside this class are not excluded, and the market maker is Bayesian only on
the equilibrium path.
\item The research club is one institution among several. A vendor charging
fees, or individually purchased copies of the report, lead to different entry
thresholds. Any of them satisfies part A, because part A uses only aggregate
solvency.
\item Outside \(a=0\) the floor \(\VJ\) has no closed form, and the boundary
between information-dominated and capacity-dominated floors is exact only for
\(a=0\). The sharp upper bound \(\VJ\le y_\star(V_{\mathrm I}+V_{\mathrm{IV}})\)
of Theorem~\ref{fl:thm:C} is likewise proved only for \(a=0\). We do not prove that \(\Phi^*\) is single peaked when \(a>0\).
\item The filtering theorems of Fujisaki, Kallianpur and Kunita and of Kalman
and Bucy are cited, not reproved. The formal development covers the algebra
only.
\item No public information channel other than order flow is present.
\item The single-cost bounds have well-known relatives in the literature,
starting with \citet{grossmanstiglitz1980} and \citet{kyle1985}. Information
acquisition in dynamic models of informed trading is studied by
\citet{banerjeebreondrish2020,banerjeebreondrish2022}, for a single trader
and a static value, without a capacity cost. \citet{davilaparlatore2021}
study trading costs and price informativeness in competitive
CARA--normal markets. \citet{chauvayanos2008} solve the stationary
monopoly with a moving fundamental and free information, where the price
error vanishes as the trading interval does; \citet{garleanupedersen2013}
treat quadratic trading costs for a price taker;
\citet{kyleobizhaevawang2018} obtain smooth trading among several
overconfident traders with given signal precision; and \citet{cetin2025}
treats a quadratic penalty for one insider with a static value. Speed and
fundamental research are studied with other information structures by
\citet{biaisfoucaultmoinas2015}, \citet{foucaulthombertrosu2016},
\citet{dugastfoucault2018}, \citet{baldaufmollner2020} and
\citet{huangyueshen2021}. None of these states a budget identity over
adapted strategies or the superadditive floor of this chapter.
Markets for non-rival information are studied by
\citet{admatipfleiderer1986,admatipfleiderer1988} and \citet{veldkamp2006}.
In \citet{admatipfleiderer1988} a monopolistic seller of information to
traders in a static Kyle market sells to a single buyer, because
competition among buyers would dissipate the rent. None of these papers
treats a research club in a continuous-time market with a moving
fundamental and rented capacity, and the finite bound on the number of
active members in part~E of Theorem~\ref{jt:thm:joint} is, to our
knowledge, not in them. A targeted search found no prior statement of
parts~A to~E.
\end{enumerate}

\endgroup

% ===== module fl =====
\begingroup
\providecommand{\E}{}\renewcommand{\E}{\mathbb E}
\providecommand{\av}{}\renewcommand{\av}[1]{\langle #1\rangle}
\providecommand{\VJ}{}\renewcommand{\VJ}{V_{\mathrm J}}
\providecommand{\VI}{}\renewcommand{\VI}{V_{\mathrm I}}
\providecommand{\VIV}{}\renewcommand{\VIV}{V_{\mathrm{IV}}}
\section{Laws I to IV in one discrete-time economy}\label{mod:fl}

Theorem~\ref{jt:thm:joint} joins the costs of information, capacity and
entry in continuous time and without a deadline. This section places
them, together with the announcement deadline of
Chapter~\ref{sec:strategic}, in one economy with batch auctions. Three
questions are answered. First, the revenue cap and the budget identity
of part~A survive batching and a deadline: an orthogonality argument
gives a per-batch revenue cap and a sharpened capacity inequality that
use neither the form of the strategies nor a Gaussian law
(Lemma~\ref{fl:lem:batch}), and survival-weighted averaging gives one
budget identity (Theorem~\ref{fl:thm:A}), which is attained when the
prior error equals the long-run error (Theorem~\ref{fl:thm:B}). Second,
the superadditivity of part~C3 is quantified for a Brownian fundamental:
the joint floor is \(\VI\,y(y^2+3)/4\), where \((y-1/y)^3=4\VIV/\VI\)
and \(\VI\), \(\VIV\) are the two single-cost floors, and it never
exceeds their sum by a factor above the root \(y_\star\) in
\((1,\infty)\) of \(y^3=(y^2-1)^2\) (Theorem~\ref{fl:thm:C}). A longer
batch interval raises the floor at first order
(Theorem~\ref{fl:thm:D}). Third, in the deadline corner without
diffusion the revenue envelope is explicit, it peaks at one third of
the prior variance, and a capacity rent \(k\) moves the peak of the
solvency envelope up by \(\sqrt{2k\Sigma_0/3}\) to leading order
(Theorem~\ref{fl:thm:E}). The floors of this section are solvency
bounds. No equilibrium is solved in this section (Sections~\ref{mod:jbs}
and~\ref{jmc:sec} solve the seasoned batch equilibrium and compute an
unseasoned path with all four costs active), and for
a moving fundamental with a prior error above the long-run error the
bound is not shown to be sharp.

\subsection{The economy}\label{fl:sec:economy}

\emph{Notation.} Time is discrete in this section. The noise intensity
\(\sigma_z\) of Definition~\ref{jt:def:market} is written \(\sigma\), as
in Chapter~\ref{sec:strategic}. The brackets \(\av{\cdot}\) denote
survival-weighted averages over batches, defined below, and \(H\) denotes
an innovation rate; in the earlier sections of this chapter \(\av{\cdot}_H\) is
a time average over a horizon \(H\). The letter \(Q\) is the variance of
an increment of the fundamental, and order flow is \(\zeta_t\).

Periods \(t=1,2,\dots\) have length \(\Delta>0\). Period \(t\) takes
place with probability \(q^{t-1}\), \(q=e^{-\nu\Delta}\), independently
of everything else, where \(\nu\ge0\) is the announcement rate. For a
sequence \((z_t)\) put \(\av z=(1-q)\sum_{t\ge1}q^{t-1}z_t\) when
\(q<1\), and \(\av z=\lim_{K\to\infty}K^{-1}\sum_{t\le K}z_t\) when
\(q=1\); all averages that occur are assumed to exist and to be finite.
The fundamental is \(\mu_t=\alpha\mu_{t-1}+\eta_t\) with
\(\alpha=e^{-a\Delta}\), \(a\ge0\), and increments \(\eta_t\) of mean
zero and variance \(Q=\Sigma(1-\alpha^2)/(2a)\) (\(Q=\Sigma\Delta\) if
\(a=0\)). Noise orders \(u_t\) are independent and identically
distributed with mean zero and variance \(\sigma^2\Delta\).

Research produces an increasing family of \(\sigma\)-fields
\(\mathcal Y_t\), which contain the initial public information, and
\(\hat\mu_t=\E[\mu_t\mid\mathcal Y_t]\). We assume that \((u_t)\) is
independent of \((\mu,\mathcal Y)\), and that \(\eta_t\) has mean zero
conditionally on \(\mathcal Y_{t-1}\), \(\mu_{t-1}\) and \(u_{<t}\):
research does not reveal future increments. Insider \(i\)'s order
\(x_{i,t}\) is a square-integrable function of
\((\mathcal Y_t,u_{<t})\). Order flow is \(\zeta_t=x_t+u_t\) with
\(x_t=\sum_ix_{i,t}\), and the price is
\(p_t=\E[\mu_t\mid\mathcal F_t]\), where \(\mathcal F_t\) is generated
by the initial public information and \(\zeta_{\le t}\). Put
\[
\begin{gathered}
 P_t=\E(\mu_t-p_t)^2,\quad s_t=\E(\mu_t-\hat\mu_t)^2,\quad G_t=P_t-s_t,
 \quad h_t=\E(p_t-\alpha p_{t-1})^2,\\
 m_t=\E[x_t(\mu_t-p_t)],\quad X_{i,t}=\E x_{i,t}^2,\quad P_0=\E(\mu_0-p_0)^2 .
\end{gathered}
\]
Since \(\mu_t-\alpha p_{t-1}=(\mu_t-p_t)+(p_t-\alpha p_{t-1})\) with
orthogonal summands, and
\(\mu_t-\alpha p_{t-1}=\alpha(\mu_{t-1}-p_{t-1})+\eta_t\),
\begin{equation}\label{fl:eq:pyth}
 h_t+P_t=\alpha^2P_{t-1}+Q .
\end{equation}
Insider \(i\) rents a constant capacity \(T_i>0\) at \(kT_i\) per unit
time, \(k>0\), pays \(x_{i,t}^2/(2T_i\Delta)\) per batch, and pays a
fixed charge \(f\Delta\) per batch, \(f\ge0\). Research of pooled
precision rate \(R\) costs \(C_R\ge\chi R\) per unit time. In rates,
\(m=\av{m_t}/\Delta\), \(X_i=\av{X_{i,t}}/\Delta^2\),
\(H=\av{h_t}/\Delta\), \(V=\av{P_t}\), \(\bar s=\av{s_t}\),
\(G=V-\bar s\), \(T=\sum_iT_i\). A profile is \emph{solvent} if
\[
 \Pi=m-\sum_{i\le N}\Bigl(\frac{X_i}{2T_i}+kT_i+f\Bigr)-C_R\ \ge0 .
\]
As \(\Delta\downarrow0\) with \(\nu=0\) these are the definitions of
Section~\ref{jt:sec:model}.

\subsection{Batch inequalities and the budget identity}

\begin{lemma}[batch inequalities]\label{fl:lem:batch}
For every profile and every \(t\), with
\(m_{i,t}=\E[x_{i,t}(\mu_t-p_t)]\),
\begin{equation}\label{fl:eq:batch}
 m_t\le\sigma\sqrt{\Delta\,\frac{h_tG_t}{h_t+G_t}},\qquad
 m_{i,t}^2\le X_{i,t}\Bigl(G_t-\frac{m_t^2}{\sigma^2\Delta}\Bigr),
\end{equation}
where the first bound is read as \(m_t\le0\) if \(h_tG_t=0\). The
strategies need not be linear and no law is assumed Gaussian.
\end{lemma}
\begin{proof}
Let \(e=\hat\mu_t-p_t\), \(d=p_t-\alpha p_{t-1}\) and
\(\bar u=u_t/(\sigma\sqrt\Delta)\). Because \(u\) is independent of
\((\mu,\mathcal Y)\), \(\hat\mu_t\) is also the conditional expectation
of \(\mu_t\) given \(\mathcal Y_t\) and \(u_{\le t}\), and \(p_t\), \(d\),
\(\zeta_t\) and \(x_{i,t}\) are measurable with respect to these. Hence
\(\mu_t-\hat\mu_t\) is orthogonal to each of them, \(\E e^2=G_t\), and
\(\E[de]=\E[d(\mu_t-p_t)]-\E[d(\mu_t-\hat\mu_t)]=0\). In the same way
\(\E[\zeta_te]=0\), so
\(\E[x_te]=-\E[u_te]=\E[u_tp_t]=\E[u_td]\), where the last two steps use
that \(u_t\) has mean zero and is independent of
\((\mathcal Y_t,u_{<t})\). Also \(m_t=\E[x_te]\). With
\(\gamma=\E[\bar ud]=m_t/(\sigma\sqrt\Delta)\) we therefore have
\(\E[\bar ue]=-\gamma\). Bessel's inequality for the unit vector
\(\bar u\) against the orthogonal pair \(d,e\) reads
\(\gamma^2/h_t+\gamma^2/G_t\le1\) if \(h_tG_t>0\), and \(\gamma=0\)
otherwise. For the second bound write \(e=-\gamma\bar u+e_\perp\) with
\(e_\perp\) orthogonal to \(\bar u\). The order \(x_{i,t}\) is orthogonal
to \(\bar u\), so \(m_{i,t}=\E[x_{i,t}e]=\E[x_{i,t}e_\perp]\), and
\(\E e_\perp^2=G_t-\gamma^2\). The Cauchy--Schwarz inequality gives the
claim.
\end{proof}

With perfectly informed insiders, a constant value and \(s_t=0\), one has
\(G_t=P_t\) and \(h_t+G_t=P_{t-1}\), and the first bound is the
constraint \(\sigma\sqrt{\Delta\,h_jS_j/S_{j-1}}\) in the batch form of
Theorem~J3 (Section~\ref{sec:law3-floor}), which is proved there by a
different argument. The research error inside the cap and the second
bound are added here. Linear Gaussian profiles satisfy the first bound
with equality.

\begin{proposition}[averaged innovation]\label{fl:prop:H}
\(\displaystyle \Delta H=Q+\alpha^2(1-q)P_0-(1-\alpha^2q)V\).
\end{proposition}
\begin{proof}
Average \eqref{fl:eq:pyth} using \(\av{P_{t-1}}=(1-q)P_0+qV\).
\end{proof}

\noindent As \(\Delta\downarrow0\), \(H\to\Sigma+\nu P_0-(2a+\nu)V\): a
deadline acts on revenue like an additional reversion \(\nu/2\) and an
additional diffusion \(\nu P_0\). If \(P_0=V\), then
\(H=(Q-(1-\alpha^2)V)/\Delta\) and \(\nu\) drops out.

\begin{theorem}[budget identity with batches and a deadline]\label{fl:thm:A}
Let a profile with \(N\ge1\) insiders be solvent. Then \(G>0\),
\begin{equation}\label{fl:eq:cap}
 0<m\le c:=\sigma\sqrt{\frac{HG}{G+\Delta H}},\qquad
 G_e:=G-\frac{\Delta m^2}{\sigma^2}>0,
\end{equation}
and with \(r=\sqrt{2k/G_e}\),
\begin{equation}\label{fl:eq:identity}
 m(1-r)-Nf-\chi R=\Pi+(C_R-\chi R)+\frac{(m-rG_eT)^2}{2TG_e}
 +\Bigl(\sum_i\frac{X_i}{2T_i}-\frac{m^2}{2TG_e}\Bigr),
\end{equation}
every term on the right being nonnegative. Consequently
\begin{equation}\label{fl:eq:J}
 Nf+\chi R\le\Xi:=\max_{0\le M\le c}M\Bigl(1-\sqrt{\frac{2k}{G-\Delta M^2/\sigma^2}}\Bigr),
 \qquad T\,G_e\ge2(Nf+C_R+kT).
\end{equation}
\end{theorem}
\begin{proof}
The map \((h,G)\mapsto\sqrt{hG/(h+G)}\) is concave on the nonnegative
quadrant, because \(hG/(h+G)\) is concave and positively homogeneous of
degree one. The map
\((X,G,M)\mapsto\sqrt{X\,(G-M^2/(\sigma^2\Delta))}\) is concave where
\(G\ge M^2/(\sigma^2\Delta)\), as a geometric mean of two nonnegative
concave functions. Jensen's inequality for the weights of
\(\av{\cdot}\), applied to \eqref{fl:eq:batch} and to
\(|m_{i,t}|\), gives \(m\le c\) and \(m_i^2\le X_iG_e\), where
\(m_i=\av{m_{i,t}}/\Delta\) and \(G_e\ge G\,G/(G+\Delta H)\ge0\) by the
first bound. Solvency and \(k>0\) give \(m\ge kT>0\), hence \(c>0\),
\(G>0\) and \(G_e>0\). The identity \eqref{fl:eq:identity} follows by
inserting the definition of \(\Pi\) and \(r^2G_e=2k\), as in Step~3 of
the proof of part~A of Theorem~\ref{jt:thm:joint}. Its last bracket is
nonnegative because
\(\sum_iX_i/T_i\ge\sum_im_i^2/(G_eT_i)\ge m^2/(G_eT)\). The first claim
of \eqref{fl:eq:J} follows because \(0<m\le c\) and \(G_e\) is the
denominator at \(M=m\). Finally
\(\Pi\le m-m^2/(2TG_e)-kT-Nf-C_R\le TG_e/2-kT-Nf-C_R\).
\end{proof}

Compared with \eqref{jt:eq:identity}, the gap \(G\) is replaced by
\(G_e\le G\) and the slack \((c(V)-m)(1-r)\) is absorbed in the maximum
\(\Xi\); as \(\Delta\downarrow0\), \(G_e\to G\) and \(\Xi\to c\,(1-\sqrt{2k/G})\)
when \(G\ge2k\).

\paragraph{Where each law sits.}
Law~I is the inequality \(TG_e\ge2(Nf+C_R+kT)\), which gives
\(V\ge\bar s+2(Nf+C_R+kT)/T\): information cost and the knowledge floor
add. Law~II is \(\bar s\) together with the cap \(c\), which is finite
because the fundamental moves or has a finite prior variance and
trading is noisy. Law~IV is the factor \(1-r\). Law~III is the case
\(\Sigma=a=0\) with a deadline (Theorem~\ref{fl:thm:E}).

\subsection{The seasoned market: an exact floor}

Let the fundamental be Gaussian, let research be one Gaussian
observation of \(\mu_t\) per period with precision \(R\Delta\), observed
by all insiders, and let the research error be stationary,
\(s_t=s\) for all \(t\). Then
\[
 R=\rho_\Delta(s):=\frac{Q-(1-\alpha^2)s}{\Delta\,s\,(\alpha^2s+Q)},
\]
which tends to the function \(\rho(s)=(\Sigma-2as)/s^2\) of
Section~\ref{jt:sec:model} as \(\Delta\downarrow0\). Call the market
\emph{seasoned} if \(P_0=V\), and for \(g=V-s>0\) put
\(H(V)=(Q-(1-\alpha^2)V)/\Delta\) and, when \(H(V)\ge0\),
\begin{equation}\label{fl:eq:Psi}
 \Psi_\Delta(V,s)=\sigma\sqrt{H(V)}\Bigl(\sqrt{\frac{g}{g+\Delta H(V)}}-\sqrt{\frac{2k}{g}}\Bigr)
 -\chi\rho_\Delta(s).
\end{equation}

\begin{theorem}[sharpness in the seasoned market]\label{fl:thm:B}
\begin{enumerate}
\item[(i)] Let \(V=s+g\) with \(g>0\) and \(H(V)>0\), and let the
initial information be stationary: \(\mu_0-\hat\mu_0\sim\mathcal N(0,s)\)
is independent of \((\hat\mu_0,p_0)\) and
\(\hat\mu_0-p_0\sim\mathcal N(0,g)\) is independent of \(p_0\). There is
a stationary seasoned linear profile with error \(V\) for which all
terms on the right of \eqref{fl:eq:identity} except \(\Pi\) vanish and
\(\Pi=\Psi_\Delta(V,s)-Nf\).
\item[(ii)] If
\[
 \text{\rm(M)}\qquad g^4\ge2k\,(g+\Delta H(V))^3,
\]
then \(\Xi-\chi\rho_\Delta(s)=\Psi_\Delta(V,s)\) at \(G=g\),
\(H=H(V)\). Hence every solvent profile with \(P_0\le V\), error \(V\)
and stationary research error \(s=s_\Delta(R)\) at which {\rm(M)} holds
satisfies \(\Psi_\Delta(V,s)\ge Nf\).
\item[(iii)] Let \(\VJ^\Delta=\inf\{s+g:\Psi_\Delta(s+g,s)\ge Nf\}\). If
{\rm(M)} holds at every \((V,s)\) with \(V\le\VJ^\Delta\) and
\(\Xi-\chi\rho_\Delta(s)\ge Nf\), then \(\VJ^\Delta\) is the infimum of
the errors of solvent profiles with \(P_0\le V\) and stationary research
error. If \(\chi>0\) and the surplus function \(\Psi\) of
Section~\ref{jt:sec:model} exceeds \(Nf\) at some point
\((V^\circ,s^\circ)\), this condition holds for all sufficiently small
\(\Delta\).
\end{enumerate}
\end{theorem}
\begin{proof}
(i) Let each insider submit \(b\,(\hat\mu_t-\alpha p_{t-1})/N\) with
\(b^2=\sigma^2\Delta\cdot\Delta H/(g(g+\Delta H))\), \(H=H(V)\). The
estimate \(\hat\mu_t\) is a Gaussian autoregression with innovation
variance \(\alpha^2s+Q-s\), observed by the market through
\(\zeta_t\). If \(\E(\hat\mu_{t-1}-p_{t-1})^2=g\), then
\(\hat\mu_t-\alpha p_{t-1}\) has variance \(\alpha^2g+\alpha^2s+Q-s=g+\Delta H\),
and the posterior variance after observing \(\zeta_t\) is
\((g+\Delta H)\sigma^2\Delta/(b^2(g+\Delta H)+\sigma^2\Delta)=g\) by the
choice of \(b\). So the gap is constant, \(P_t=V\), \(h_t=\Delta H\),
\(m=bg/\Delta=c\), \(G_e=g^2/(g+\Delta H)\) and
\(\sum_iX_i=N^{-1}b^2(g+\Delta H)/\Delta^2=c^2/(NG_e)\). Choose
\(T_i=m/(NrG_e)\); then the square and the last bracket of
\eqref{fl:eq:identity} vanish. Take \(C_R=\chi R\). Finally
\(c\,r=\sigma\sqrt{2kH/g}\), which gives \(c(1-r)-\chi R=\Psi_\Delta\).

(ii) The derivative of the maximand in \eqref{fl:eq:J} with respect to
\(M\) is \(1-\sqrt{2k}\,G\,(G-\Delta M^2/\sigma^2)^{-3/2}\), which is
decreasing in \(M\) and at \(M=c\) equals
\(1-\sqrt{2k}\,(g+\Delta H)^{3/2}/g^2\). Under {\rm(M)} this is
nonnegative, so the maximum is at \(M=c\) and equals \(c(1-r)\). For a
profile with \(P_0\le V\), Proposition~\ref{fl:prop:H} gives
\(H\le H(V)\), and \(c\) and \(\Xi\) are nondecreasing in \(H\); now
apply \eqref{fl:eq:J}.

(iii) The first statement combines (i) and (ii). For the second,
\(\Psi_\Delta\to\Psi\) pointwise, so \(\VJ^\Delta\le V^\circ\) for small
\(\Delta\), and \(V^\circ<V_0\), where \(V_0=\Sigma/(2a)\) for \(a>0\)
and \(V_0=\infty\) for \(a=0\). On the set in question \(g>2k\) and
\(\sigma\sqrt\Sigma\,(1-\sqrt{2k/g})\ge\Xi\ge\chi\rho_\Delta(s)\),
because \(c\le\sigma\sqrt{H}\le\sigma\sqrt\Sigma\). For \(s\le V^\circ\)
and small \(\Delta\), \(\rho_\Delta(s)\) is bounded below by a positive
constant. Hence \(g/(2k)\) is bounded away from \(1\), while
\(\Delta H/g\le\Sigma\Delta/(2k)\) tends to zero, and {\rm(M)}, which
reads \(g/(2k)\ge(1+\Delta H/g)^3\), holds.
\end{proof}

The announcement rate does not enter \eqref{fl:eq:Psi}. As
\(\Delta\downarrow0\), \(\Psi_\Delta\) tends to the joint surplus function
\(\Psi(V,s)=c(V)(1-\sqrt{2k/(V-s)})-\chi\rho(s)\) of
Section~\ref{jt:sec:model}, so parts~C and~D of
Theorem~\ref{jt:thm:joint} describe the seasoned floor in the limit of
frequent batches, with or without a deadline.

\subsection{The sharp superadditivity constant}

Part~C3 of Theorem~\ref{jt:thm:joint} states that the joint floor
exceeds the sum of the two single-cost floors. For a Brownian
fundamental the excess can be computed. Let \(a=0\) and
\(0\le F<\bar c\) in the continuous-time economy of this chapter, with
\(\theta=\chi\sqrt\Sigma/\sigma\), \(\varphi=F/\bar c\) and
\(\kappa=2k\) as in part~C4, and write \(\VI=\VI(F)=\sqrt{\theta/(1-\varphi)}\),
\(\VIV=\VIV(F)=\kappa/(1-\varphi)^2\) and \(\VJ=\VJ(F)\). Define
\begin{equation}\label{fl:eq:y}
 \beta=\frac{\VIV}{\VI}=\frac{2k\,\sigma^{1/2}}{\chi^{1/2}\Sigma^{1/4}(1-\varphi)^{3/2}},\qquad
 y=z+\sqrt{1+z^2},\quad z=(\beta/2)^{1/3},
\end{equation}
equivalently \(y>1\) with \((y-1/y)^3=4\beta\). The map
\(\beta\mapsto y\) is an increasing bijection of \((0,\infty)\) onto
\((1,\infty)\). Let \(y_\star\) be the unique root in \((1,\infty)\) of
\begin{equation}\label{fl:eq:ystar}
 y^3=(y^2-1)^2,\qquad y_\star=1.90516616775401\ldots,
\end{equation}
and \(\beta_\star=(y_\star-1/y_\star)^3/4=0.657414531688633\ldots\) (digits
truncated). The root is unique because, for \(y>1\), the equation is
\(y^{1/2}-y^{-3/2}=1\), whose left side is strictly increasing, vanishes
at \(1\) and is unbounded.

\begin{theorem}[one-ratio law]\label{fl:thm:C}
In the setting above:
\begin{enumerate}
\item[(C1)] \(\displaystyle\VJ=\VI\,\frac{y(y^2+3)}4\), with
\(s_{\mathrm J}=\VI\,y\) and
\(g_{\mathrm J}=\VI\,y(y^2-1)/4=\VIV\,\bigl(y^2/(y^2-1)\bigr)^2\).
\item[(C2)] The superadditivity gap is
\[
 \Gamma:=\VJ-\VI-\VIV=\VI\,\frac{(y-1)(6y^3+2y^2-y-1)}{4y^3}>0 .
\]
\item[(C3)] \(\Gamma\sim\tfrac32\,2^{-1/3}\VI^{2/3}\VIV^{1/3}\) as
\(\beta\to0\) and \(\Gamma\sim3\cdot2^{-1/3}\VI^{2/3}\VIV^{1/3}\) as
\(\beta\to\infty\).
\item[(C4)] For all values of \(\Sigma,\sigma,\chi,k>0\) and
\(0\le F<\bar c\),
\[
 \VI+\VIV<\VJ\le y_\star\,(\VI+\VIV),
\]
with equality on the right if and only if \(\beta=\beta_\star\). The
ratio \(\VJ/(\VI+\VIV)\) is a function of \(\beta\) alone, strictly
increasing on \((0,\beta_\star]\) and strictly decreasing on
\([\beta_\star,\infty)\), with limit \(1\) at both ends.
\item[(C5)] \(s_{\mathrm J}>g_{\mathrm J}\) if and only if \(y<\sqrt5\),
that is \(\beta<16/(5\sqrt5)\). This is the boundary of part~D3.
\end{enumerate}
\end{theorem}
\begin{proof}
(C1) In \eqref{jt:eq:closed}, \(\omega^3=4\kappa\theta\) and
\(\omega/(2\sqrt{(1-\varphi)\theta})=(\kappa/(2(1-\varphi)^{3/2}\theta^{1/2}))^{1/3}=z\),
so \(s_{\mathrm J}=\VI\,(z+\sqrt{z^2+1})=\VI\,y\). Then
\(g_{\mathrm J}=\kappa s_{\mathrm J}^2/\omega^2=\VIV\,y^2/(4z^2)\), and
\(z=(y^2-1)/(2y)\), \(\VIV=2z^3\VI\) give the two forms of
\(g_{\mathrm J}\) and the sum. (C2) Subtract
\(\VI+\VIV=\VI\,(1+(y^2-1)^3/(4y^3))\) and use
\(y^4(y^2+3)-4y^3-(y^2-1)^3=(y-1)(6y^3+2y^2-y-1)\); the last factor is
positive for \(y\ge1\). (C3) \(y-1\sim z\) as \(z\to0\) and \(y\sim2z\)
as \(z\to\infty\). (C4) Let \(n(y)=y^4(y^2+3)\) and
\(d(y)=4y^3+(y^2-1)^3\), so that \(\VJ/(\VI+\VIV)=n/d\). Direct expansion
gives
\[
 n'd-nd'=12\,y^3(y^2+1)\bigl(y^3-(y^2-1)^2\bigr).
\]
The last factor is positive on \((1,y_\star)\) and negative on
\((y_\star,\infty)\), so \(n/d\) increases strictly up to \(y_\star\) and
decreases strictly afterwards. At \(y_\star\),
\(y^3(y^2+3)-4y^3-(y^2-1)^3=(y^2-1)\bigl(y^3-(y^2-1)^2\bigr)=0\), that
is \(n(y_\star)=y_\star\,d(y_\star)\). The limits are \(n(1)/d(1)=1\) and
\(n/d\to1\) as \(y\to\infty\). (C5)
\(g_{\mathrm J}/s_{\mathrm J}=(y^2-1)/4\), and \(y=\sqrt5\) corresponds
to \(\beta=16/(5\sqrt5)\). Since \(\beta^2=\kappa^2/((1-\varphi)^3\theta)\),
the condition \(\beta<16/(5\sqrt5)\) is
\(\theta(1-\varphi)^3>\tfrac{125}{256}\kappa^2\), which is D3.
\end{proof}

\begin{remark}[the constant is not a rounded decimal]\label{fl:rem:ystar}
The bound in (C4) holds with \(y_\star\) and with no smaller constant.
In particular \(\VJ\le1.905\,(\VI+\VIV)\) is false: at \(y=1.905\),
that is \(\beta=0.657112\) to six digits, the ratio is
\(1.90516614\ldots>1.905\). Any constant above \(y_\star\), for instance
\(1.90517\), gives a valid but unattained bound. The algebra of (C2),
(C4) and (C5), in units \(\VI=1\) and with the closed form (C1) as a
definition, is formalized in Lean~4 in the file
\texttt{JointFourLawsCore.lean}: \texttt{VJ\_le\_ystar} and
\texttt{VJ\_eq\_ystar\_iff} are the sharp bound and its equality case,
\texttt{not\_VJ\_le\_1905} is the failure of the constant \(1.905\), and
\texttt{universal\_superadditivity} contains the bound with \(1.90517\)
(Chapter~\ref{ch:lean-boundary}).
\end{remark}

The fixed charge enters only through \(1-\varphi\): it raises \(\VI\)
like \((1-\varphi)^{-1/2}\) and \(\VIV\) like \((1-\varphi)^{-2}\), so
an entry cost moves the market toward the capacity regime. By (C3) a
small capacity rent has an effect of order \(k^{1/3}\) on the floor.

\begin{theorem}[batch interval]\label{fl:thm:D}
Let \(a=0\), \(\chi,k>0\) and \(0\le F=Nf<\bar c\), and let
\(\VJ^\Delta\) be the seasoned floor of Theorem~\ref{fl:thm:B}(iii) at
batch interval \(\Delta\). Then, with \(y\) as in \eqref{fl:eq:y},
\[
 \frac{d\VJ^\Delta}{d\Delta}\Big|_{\Delta=0^+}=\Sigma\Bigl(\sqrt{\frac{g_{\mathrm J}}{2k}}-\frac12\Bigr)
 =\Sigma\Bigl(\frac{y^2}{(1-\varphi)(y^2-1)}-\frac12\Bigr)>\frac\Sigma2 .
\]
\end{theorem}
\begin{proof}
With \(\delta=\Sigma\Delta\) and \(g=V-s\), \eqref{fl:eq:Psi} reads
\(\Psi_\Delta=\bar c\,[\sqrt{g/(g+\delta)}-\sqrt{\kappa/g}]-\chi\Sigma/(s(s+\delta))\).
By Theorem~\ref{fl:thm:B}(iii), for small \(\Delta\) the floor is the
minimum of \(s+g\) subject to \(\Psi_\Delta\ge F\). At \(\delta=0\) the
minimizer \((s_{\mathrm J},g_{\mathrm J})\) is unique and nondegenerate
(proof of (C4) of Theorem~\ref{jt:thm:joint}: \((s\,u(s))'>0\), so
\(h''>0\) at the minimizer), with multiplier
\(\lambda=\partial_g\Psi=\partial_s\Psi>0\), where
\(\lambda=2\chi\Sigma/s^3\) and \(\bar c/(2g)=\lambda\sqrt{g/\kappa}\).
By the implicit function theorem the minimizer and the floor are
differentiable in \(\delta\) at \(0\), and
\(d\VJ^\Delta/d\delta=-\partial_\delta\Psi/\lambda
 =-(\chi\Sigma/s^3-\bar c/(2g))/\lambda=\sqrt{g/\kappa}-\tfrac12\). Insert
\(g_{\mathrm J}\) from (C1). The inequality holds because
\(y^2/((1-\varphi)(y^2-1))>1\).
\end{proof}

Batching has two opposite effects: it lowers the research bill needed
for a given error after the batch, and it lowers the revenue that one
batch can raise. The second effect dominates at first order. Here \(V\)
is measured after the batch; the error before the batch,
\(V+\Sigma\Delta\), rises by more.

\subsection{The deadline corner: Law III}

Let \(\Sigma=a=0\), \(P_0=\Sigma_0\) and \(\nu>0\), and let the
insiders know the value, \(s_t=0\). Define the revenue envelope of one
lot,
\begin{equation}\label{fl:eq:env}
 \mathcal G(V)=\sup\Bigl\{\sigma\!\int_0^\infty\! e^{-\nu t}\sqrt{h(t)}\,dt:\ h\ge0,\
 \int_0^\infty h\,dt\le\Sigma_0,\ \int_0^\infty e^{-\nu t}h\,dt=\Sigma_0-V\Bigr\},
 \qquad 0<V<\Sigma_0 .
\end{equation}
This is the constraint set of the continuous-time problem in
Theorem~J3 with the lifetime-weighted error
\(V=\Sigma_0-\int_0^\infty e^{-\nu t}h\,dt\) held fixed. The function
\(\mathcal G\) is concave, as the value of a concave programme whose
constraints are linear in \((h,V)\); put
\(\bar{\mathcal G}(V)=\sup_{V'\ge V}\mathcal G(V')\). For
\(\vartheta>-1\) let
\[
 I_1=\int_0^1\frac{w\,dw}{(1+\vartheta w)^2},\quad
 I_2=\int_0^1\frac{w^2\,dw}{(1+\vartheta w)^2},\quad
 J=\int_0^1\frac{w\,dw}{1+\vartheta w},
\]
so that \(J=(\vartheta-\ln(1+\vartheta))/\vartheta^2\),
\(I_1=(\ln(1+\vartheta)-\vartheta/(1+\vartheta))/\vartheta^2\) and
\(I_2=(\vartheta+\vartheta/(1+\vartheta)-2\ln(1+\vartheta))/\vartheta^3\)
for \(\vartheta\ne0\).

\begin{theorem}[lot envelope]\label{fl:thm:E}
\begin{enumerate}
\item[(E1)] The envelope is given parametrically by
\[
 V=\Sigma_0\Bigl(1-\frac{I_2}{I_1}\Bigr),\qquad
 \mathcal G(V)=\sigma\sqrt{\frac{\Sigma_0}{\nu}}\;\frac{J}{\sqrt{I_1}},\qquad
 \vartheta\in(-1,\infty),
\]
and every \(V\in(0,\Sigma_0)\) is attained. The optimizer is
\(h(t)\propto\bigl(e^{-\nu t}/(1+\vartheta e^{-\nu t})\bigr)^2\).
\item[(E2)] The maximum of \(\mathcal G\) is at \(\vartheta=0\):
\(V=\Sigma_0/3\) and \(\mathcal G=\sigma\sqrt{\Sigma_0/(2\nu)}=G_{\max}\).
These are the error and the profit of the single insider in the
continuous-time limit of Chapter~\ref{sec:strategic}. Hence
\(\bar{\mathcal G}(V)=G_{\max}\) for \(V\le\Sigma_0/3\) and
\(\bar{\mathcal G}(V)=\mathcal G(V)\) for \(V\ge\Sigma_0/3\).
\item[(E3)] Let \(\Delta>0\) and let \(h_t\ge0\), \(t\ge1\), satisfy
\(\sum_th_t\le\Sigma_0\). Put
\(V_\Delta=\Sigma_0-\sum_{t\ge1}q^{t-1}h_t\). Then
\[
 \sigma\sum_{t\ge1}q^{t}\sqrt{\Delta\,h_t}\ \le\ \bar{\mathcal G}(V_\Delta).
\]
Consequently, for any number of insiders and any strategies of the
form of Section~\ref{fl:sec:economy}, the aggregate expected profit on a
lot in the baseline model of
Chapter~\ref{sec:strategic}, where auction \(t\) takes place with
probability \(q^t\), is at most \(\bar{\mathcal G}(V_\Delta)\); and in
the economy of this section \(m\le\frac{e^{\nu\Delta}-1}{\Delta}\,\bar{\mathcal G}(V)\).
\item[(E4)] With capacity rent \(k>0\), every solvent profile with
aggregate fixed charge \(F=Nf\) satisfies
\[
 F\le\frac{e^{\nu\Delta}-1}{\Delta}\;\bar{\mathcal G}(V)\Bigl(1-\sqrt{\frac{2k}{V}}\Bigr).
\]
As \(\Delta\downarrow0\) the right side tends to
\(B_k(V)=\nu\,\bar{\mathcal G}(V)(1-\sqrt{2k/V})\), and as
\(k\downarrow0\) the maximizer of \(B_k\) is
\[
 V_k=\frac{\Sigma_0}3+\sqrt{\frac{2k\Sigma_0}3}+O(k).
\]
\end{enumerate}
\end{theorem}
\begin{proof}
(E1) The programme is concave with linear constraints, so the
Karush--Kuhn--Tucker conditions are sufficient. With \(w=e^{-\nu t}\)
and multipliers \(\ell_1\) for the equality and \(\ell_2\ge0\) for the
budget they read \(\sqrt h=\sigma w/(2(\ell_1w+\ell_2))\). If
\(\ell_2=0\), \(h\) is constant and not integrable; so \(\ell_2>0\),
the budget binds, and \(\vartheta=\ell_1/\ell_2>-1\) because \(h\) must
be finite on \((0,1]\). Thus \(h=C\,(w/(1+\vartheta w))^2\), and with
\(dt=dw/(\nu w)\) the budget gives \(C=\nu\Sigma_0/I_1\), the equality
constraint gives \(\Sigma_0-V=\Sigma_0I_2/I_1\), and the objective is
\(\sigma\sqrt C\,J/\nu\). Conversely, for each \(\vartheta>-1\) this
\(h\) satisfies the conditions and is optimal for its own \(V\). The
ratio \(I_2/I_1\) is continuous in \(\vartheta\), tends to \(1\) as
\(\vartheta\downarrow-1\) and to \(0\) as \(\vartheta\to\infty\), so every
\(V\in(0,\Sigma_0)\) occurs.
(E2) The multiplier \(\ell_1\) is the derivative of \(\mathcal G\) with
respect to \(\Sigma_0-V\), so \(d\mathcal G/dV=-\ell_1\) has the sign of
\(-\vartheta\); by concavity the maximum is where \(\vartheta=0\), and
there \(I_1=J=\tfrac12\), \(I_2=\tfrac13\).
(E3) Set \(h(t)=h_n/\Delta\) on \([(n-1)\Delta,n\Delta)\). Then
\(\int h\,dt=\sum h_n\le\Sigma_0\),
\(\int e^{-\nu t}\sqrt h\,dt\ge\sum_nq^n\sqrt{\Delta h_n}\), and
\(\int e^{-\nu t}h\,dt=\frac{1-q}{\nu\Delta}\sum_nq^{n-1}h_n\le\Sigma_0-V_\Delta\).
So the continuous schedule is feasible for an error
\(V'\ge V_\Delta\), and
\(\sigma\sum q^n\sqrt{\Delta h_n}\le\mathcal G(V')\le\bar{\mathcal G}(V_\Delta)\)
(if \(V'=\Sigma_0\) then \(h=0\)). For the consequences,
Lemma~\ref{fl:lem:batch} with \(G_t=P_t\) gives
\(m_t\le\sigma\sqrt{\Delta h_t}\), and \eqref{fl:eq:pyth} gives
\(h_t=P_{t-1}-P_t\), so \(\sum h_t\le\Sigma_0\). In the economy of this
section \(V=\av{P_t}=\Sigma_0-\sum_tq^{t-1}h_t=V_\Delta\) and
\(m=\frac{1-q}{\Delta}\sum_tq^{t-1}m_t\le\frac{1-q}{q\Delta}\,\bar{\mathcal G}(V)\),
and \((1-q)/(q\Delta)=(e^{\nu\Delta}-1)/\Delta\) because \(q=e^{-\nu\Delta}\).
(E4) By Theorem~\ref{fl:thm:A}, \(F\le m(1-r)\) with
\(r=\sqrt{2k/G_e}\ge\sqrt{2k/V}\), because \(G_e\le G=V\); combine with
(E3). For the expansion, (E1) gives
\(V/\Sigma_0=\tfrac13+\vartheta/9+O(\vartheta^2)\) and
\(\ln\mathcal G=\ln G_{\max}-\vartheta^2/36+O(\vartheta^3)\), so
\((\ln\mathcal G)''=-9/(2\Sigma_0^2)\) at \(\Sigma_0/3\). The maximizer of
\(B_k\) lies above \(\Sigma_0/3\), where
\(\bar{\mathcal G}=\mathcal G\), and solves
\((\ln\mathcal G)'(V)+\tfrac{d}{dV}\ln(1-\sqrt{2k/V})=0\). The second
term is \(\tfrac12\sqrt{2k}\,(\Sigma_0/3)^{-3/2}(1+O(\sqrt k))\) near
\(\Sigma_0/3\), which gives
\(V_k-\Sigma_0/3=\tfrac{2\Sigma_0^2}{9}\cdot\tfrac12\sqrt{2k}\,(3/\Sigma_0)^{3/2}+O(k)=\sqrt{2k\Sigma_0/3}+O(k)\).
\end{proof}

Three remarks delimit the theorem. First, \(V_\Delta\) in (E3) weights
the error after auction \(t\) by \((1-q)q^{t-1}\). With the convention
of Chapter~\ref{sec:strategic} the lifetime-weighted error is
\(\Sigma_0-\sum_tq^th_t\ge V_\Delta\), and the bound with that error in
place of \(V_\Delta\) is not claimed. Second, the cap \(c\) of
Theorem~\ref{fl:thm:A}, which uses only the averaged innovation rate,
gives the per-lot bound \(\sigma\sqrt{(\Sigma_0-V)/\nu}\) in the limit
\(\Delta\downarrow0\), which at \(V=\Sigma_0/3\) exceeds
\(G_{\max}\) by the factor \(2/\sqrt3\): a lot born with prior
\(\Sigma_0>V\) cannot be traded at a constant rate forever, and the
exact envelope is \eqref{fl:eq:env}. Third, \(V_k\) is the maximizer of a
solvency envelope. No equilibrium of the deadline game with a capacity
rent is solved here.

\subsection{The regime map}

\begin{center}\small
\begin{tabular}{p{0.34\linewidth}p{0.58\linewidth}}
\toprule
Region & Floor or outcome\\
\midrule
Seasoned, \(a=0\), \(F\ge\bar c\) & no active solvent market\\
Seasoned, \(a=0\), \(\beta<\beta_\star\) & \(\VJ/(\VI+\VIV)\) rises with \(\beta\); information wedge larger\\
\(\beta=\beta_\star\) & compounding maximal, \(\VJ=y_\star(\VI+\VIV)\)\\
\(\beta_\star<\beta<16/(5\sqrt5)\) & \(\VJ/(\VI+\VIV)\) falls; information wedge still larger\\
\(\beta>16/(5\sqrt5)\) & capacity wedge larger\\
any \(\beta\), \(\Delta>0\) small & floor rises by more than \(\Sigma\Delta/2\) to first order\\
Seasoned, \(a>0\), \(\Delta\downarrow0\) & parts C and D of Theorem~\ref{jt:thm:joint}; \(\nu\) irrelevant\\
Lot, \(\Sigma=a=0\) & envelope \eqref{fl:eq:env}; peak \(G_{\max}\) at \(\Sigma_0/3\), shifted by \(\sqrt{2k\Sigma_0/3}\) under a capacity rent\\
\bottomrule
\end{tabular}
\end{center}
Here \(\beta_\star=0.6574\) and \(16/(5\sqrt5)=1.4311\) to four digits.

\subsection{Scope and what remains open}\label{fl:sec:scope}

\begin{enumerate}
\item Two corners are solved: the seasoned market (Laws I, II and IV)
and the lot with \(\Sigma=a=0\) (Law III). A market with \(\Sigma>0\)
and \(P_0>V\) obeys Theorem~\ref{fl:thm:A}, but the bound is not shown
to be sharp there, and no envelope that is exact for a moving
fundamental with a deadline is known.
\item The floors concern solvency. No equilibrium is solved in this
section. Section~\ref{mod:jbs} solves the seasoned batch economy with
research, capacity, a deadline and free entry in the symmetric linear
class (with uniqueness of the trading stage and non-club research
institutions established in Section~\ref{jmc:sec}), proves that it lies
on the budget surface, and computes
equilibria of the deadline lot with a capacity rent and of one economy
with all four costs active; for the lot there is no existence
proof, and for the last existence is proved at a given report quality only
(Corollaries~\ref{ji:cor:all} and~\ref{mru:cor:exist}).
\item Theorem~\ref{fl:thm:C} uses \(a=0\) and continuous trading. No
analogue of \(y_\star\) is claimed for \(a>0\) or for \(\Delta>0\);
whether \(\VJ\le y_\star(\VI+\VIV)\) holds for \(a>0\) is open.
\item Theorem~\ref{fl:thm:B} needs Gaussian channels with a stationary
start and condition {\rm(M)}, which fails for coarse batches. The exact
floor without {\rm(M)} is open; \eqref{fl:eq:J} remains a valid bound.
\item Capacities and precision rates are constant, research cost is
linear in precision, and costs and revenue are survival-weighted flows.
\item The closed form \eqref{jt:eq:closed} and the bound of Theorem~J3 at
a constant value are results of earlier chapters. The batch inequalities
with a research error, the reduction to the single ratio \(\beta\), the
constant \(y_\star\), the batch derivative and the parametric envelope
are added here. We know of no earlier statement of them; no systematic
search of the literature has been made.
\end{enumerate}
\par\endgroup

% ===== module jbs: a solved equilibrium on the joint budget surface =====
\begingroup
\providecommand{\E}{}\renewcommand{\E}{\mathbb E}
\providecommand{\av}{}\renewcommand{\av}[1]{\langle #1\rangle}
\providecommand{\VJ}{}\renewcommand{\VJ}{V_{\mathrm J}}
\providecommand{\VI}{}\renewcommand{\VI}{V_{\mathrm I}}
\providecommand{\VIV}{}\renewcommand{\VIV}{V_{\mathrm{IV}}}
\providecommand{\vr}{}\renewcommand{\vr}{\varrho}
\section{A solved equilibrium with all costs at once}\label{mod:jbs}

A solvency floor says what no market can beat. It does not say where a
market ends up when every participant optimizes. The floors of
Theorem~\ref{jt:thm:joint} and of Section~\ref{mod:fl} are of the first
kind, and Section~\ref{fl:sec:scope} records that no equilibrium with all
four costs is solved. This section solves one. The economy is the batch
economy of Section~\ref{fl:sec:economy}: a moving fundamental, noisy
batches of length \(\Delta\), an announcement rate \(\nu\), a research
report that costs \(\chi\) per unit of precision rate, capacity rented at
\(k\), and a fixed charge \(f\) with free entry. Research, capacity and
entry are chosen by the agents who pay for them.

Four things come out. First, the trading stage reduces to one scalar
equation for the gap \(g\) between what insiders know and what the price
knows (Proposition~\ref{jbs:prop:eq}); each insider's strategy is optimal
against every admissible order and every capacity, not only against
linear ones. Second, the equilibrium lies exactly on the budget surface
of Theorem~\ref{fl:thm:A}: four of its slack terms vanish, so the whole
distance between the equilibrium error and the floor is a movement along
that surface (Proposition~\ref{jbs:prop:surface}). On a grid of 27
parameter points the equilibrium error is between \(1.08\) and \(2.60\)
times the joint floor, and in every case of this club economy the excess
is under-provision of research, not excess trading rent
(Section~\ref{jmc:sec} shows that this remains true for competing
vendors and open desks, whereas with private own desks research accounts
for \(26\) to \(97\) per cent of the excess). Third, the deadline enters the
equilibrium although it does not enter the seasoned floor: in the limit
of frequent batches it acts on the insiders' first-order condition like
an additional mean reversion \(\nu/2\) (Corollary~\ref{jbs:cor:limit}).
Fourth, the deadline lot of Law~III is the transient of the same
recursion whose fixed point is the seasoned equilibrium
(Proposition~\ref{jbs:prop:path}), so all four laws can be read in one
model; the embedding is exact for trading, capacity and entry, and it
is limited for research and for sharpness in ways stated in
Section~\ref{jbs:sec:embed}.

\subsection{The game}\label{jbs:sec:game}

Notation is that of Section~\ref{fl:sec:economy}, with \(a>0\),
\(\alpha=e^{-a\Delta}\), \(q=e^{-\nu\Delta}\),
\(Q=\Sigma(1-\alpha^2)/(2a)\), \(V_0=\Sigma/(2a)\), and
\[
 c_1=q\alpha^2,\qquad S=\sigma^2\Delta,\qquad
 \iota(s)=Q-(1-\alpha^2)s,\qquad
 \rho_\Delta(s)=\frac{\iota(s)}{\Delta\,s\,(\alpha^2s+Q)} .
\]
The fundamental is Gaussian. All \(N\) insiders observe one report: a
Gaussian observation of \(\mu_t\) in each period with precision
\(\rho_\Delta(s)\Delta\), started so that its error
\(\E(\mu_t-\hat\mu_t)^2=s\in(0,V_0)\) is the same in every period. Then
\(\hat\mu_t=\alpha\hat\mu_{t-1}+\xi_t\), where the innovations \(\xi_t\)
are independent, Gaussian, of mean zero and variance \(\iota(s)\). The
state of the trading game is the \emph{pre-trade gap}
\[
 w_t=\hat\mu_t-\alpha p_{t-1}.
\]

\begin{definition}[stationary linear profile]\label{jbs:def:profile}
A \emph{symmetric stationary linear profile} is a triple \((b,\lambda,g)\)
with \(b>0\), \(\lambda>0\), \(0<g<V_0-s\), and a capacity \(T>0\) per
insider, such that
\[
 x_{i,t}=\frac bN\,w_t,\qquad p_t=\alpha p_{t-1}+\lambda\zeta_t,\qquad
 \E(\hat\mu_0-p_0)^2=g .
\]
It is \emph{Bayes consistent} if, with \(\gamma=\alpha^2g+\iota(s)\),
\begin{equation}\label{jbs:eq:bayes}
 \lambda=\frac{b\gamma}{b^2\gamma+S},\qquad g=\frac{\gamma S}{b^2\gamma+S}.
\end{equation}
\end{definition}

Under \eqref{jbs:eq:bayes} and the stationary Gaussian start of
Theorem~\ref{fl:thm:B}(i), \(p_t=\E[\mu_t\mid\mathcal F_t]\), the
pre-trade gap has variance \(\gamma\) and the post-trade gap
\(\hat\mu_t-p_t\) has variance \(g\) in every period; this is the
computation in the proof of that theorem. The market is seasoned:
\(P_0=V=s+g\). Throughout,
\[
 \phi=\frac g\gamma,\qquad y=1-\phi=\lambda b,\qquad
 \vr=\sqrt{\frac{k}{2\gamma}},\qquad
 \gamma-g=\Delta H(V),
\]
where \(H(V)=(Q-(1-\alpha^2)V)/\Delta\) is the innovation rate of
Section~\ref{mod:fl}.

\begin{definition}[deviations and payoffs]\label{jbs:def:dev}
Given a profile, a \emph{deviation} of insider \(i\) is a capacity
\(T'>0\) and orders \(x_{i,t}\) that are square-integrable functions of
\((\mathcal Y_t,u_{<t})\) with \(\av{x_i^2}<\infty\), or inactivity. The
price rule \(\lambda\) and the rivals' rules stay fixed. With
\(\tau=1/(2T'\Delta)\), the payoff per unit time is
\[
 \mathcal J_i=\frac1\Delta\,\av{x_{i,t}(\mu_t-p_t)-\tau x_{i,t}^2}-kT' ,
\]
with \(\av{\cdot}\) the survival-weighted average of
Section~\ref{fl:sec:economy} (upper limit of Ces\`aro means if \(q=1\)),
and \(0\) under inactivity. The fixed charge and the research fee are
sunk at this stage. A \emph{stationary linear equilibrium} is a Bayes
consistent profile from which no insider has a deviation with a
strictly larger payoff.
\end{definition}

The research club and free entry are those of
Definition~\ref{jt:def:club} with \(\rho_\Delta\) in place of \(\rho\):
\(N\) entrants each pay \(f\) per unit time, commission one report of
error \(s\) at the joint cost \(\chi\rho_\Delta(s)\), and play the
trading equilibrium. With \(\pi_N(s)\) the operating profit of one
insider,
\[
 \mathcal W_N(s)=N\pi_N(s)-\chi\rho_\Delta(s),\qquad
 u_N=\frac1N\max\Bigl\{0,\sup_{0<s<V_0-2k}\mathcal W_N(s)\Bigr\},
\]
and \(N^*\) is an entry equilibrium if \(u_{N^*}\ge f>u_{N^*+1}\).

\subsection{Best response}

\begin{lemma}[best response in the batch market]\label{jbs:lem:br}
Fix \(\lambda>0\), let the rivals submit \(b_{-i}w_t\) in total with
\(\theta=1-\lambda b_{-i}\in(0,1]\) and \(c_1\theta^2<1\), and put
\(n=\alpha^2\lambda^2S+\iota(s)\), \(\gamma_1=\E w_1^2\) and
\(\Gamma=(1-q)\gamma_1+qn\).
\begin{enumerate}
\item[(i)] Fix \(\tau\ge0\). Let \(A\ge0\) and \(z\) satisfy
\begin{equation}\label{jbs:eq:bellman}
 A=\theta z-(\lambda+\tau)z^2+c_1A(\theta-\lambda z)^2,\qquad
 2\upsilon z=\theta(1-2c_1\lambda A),\qquad
 \upsilon:=\lambda+\tau-c_1\lambda^2A>0 .
\end{equation}
Then every admissible order sequence has
\(\av{x_{i,t}(\mu_t-p_t)-\tau x_{i,t}^2}\le A\Gamma\), with equality for
\(x_{i,t}=zw_t\) if \(c_1(\theta-\lambda z)^2<1\). When \(q<1\) no other
sequence attains the bound, and when \(q=1\) no other linear rule
\(z'w_t\) does.
\item[(ii)] A solution of \eqref{jbs:eq:bellman} with these properties
exists and is given by
\begin{equation}\label{jbs:eq:riccati}
 A(\tau)=\frac{\theta^2}{2\bigl(\beta_\tau+\sqrt{\beta_\tau^2-c_1\lambda^2\theta^2}\bigr)},
 \qquad \beta_\tau=\lambda+\tau(1-c_1\theta^2),
\end{equation}
the smaller root of
\(4c_1\lambda^2A^2-4\beta_\tau A+\theta^2=0\). It has \(z>0\) and
\(c_1(\theta-\lambda z)^2<1\).
\item[(iii)] The value \(v(T')=A\bigl(1/(2T'\Delta)\bigr)\Gamma/\Delta-kT'\)
of the best deviation with capacity \(T'\) is strictly concave in
\(T'\) and tends to \(0\) as \(T'\downarrow0\). Hence a capacity
\(T'>0\) is optimal if and only if
\(\av{x_{i,t}^2}/\Delta^2=2kT'^2\) along the best response to \(T'\),
and then \(v(T')\ge0\).
\end{enumerate}
\end{lemma}

\begin{proof}
(i) Since
\(p_t=\alpha p_{t-1}+\lambda(x_{i,t}+b_{-i}w_t+u_t)\),
\[
 \mu_t-p_t=(\mu_t-\hat\mu_t)+\theta w_t-\lambda x_{i,t}-\lambda u_t,
 \qquad
 w_{t+1}=\alpha(\theta w_t-\lambda x_{i,t}-\lambda u_t)+\xi_{t+1}.
\]
The order \(x_{i,t}\) is a function of \((\mathcal Y_t,u_{<t})\), hence
orthogonal to \(\mu_t-\hat\mu_t\) and to \(u_t\), and \(\xi_{t+1}\) and
\(u_t\) are independent of each other and of \((w_t,x_{i,t})\). Writing
\(\varpi_t=x_{i,t}(\mu_t-p_t)-\tau x_{i,t}^2\),
\[
 \E\varpi_t=\E\bigl[\theta w_tx_{i,t}-(\lambda+\tau)x_{i,t}^2\bigr],\qquad
 \E w_{t+1}^2=\alpha^2\E(\theta w_t-\lambda x_{i,t})^2+n .
\]
For real \(x,w\), expanding in \(x\) and using the two equations in
\eqref{jbs:eq:bellman},
\[
 \theta wx-(\lambda+\tau)x^2+c_1A(\theta w-\lambda x)^2
 =-\upsilon x^2+2\upsilon z\,wx+c_1A\theta^2w^2
 =Aw^2-\upsilon(x-zw)^2 ,
\]
because \(\upsilon z^2+c_1A\theta^2=A\) is the first equation rewritten
with the second. Hence
\(\E\varpi_t+qA\,\E w_{t+1}^2=A\,\E w_t^2-\upsilon\,\E(x_{i,t}-zw_t)^2+qAn\),
and summing with weights \(q^{t-1}\),
\[
 \sum_{t=1}^Kq^{t-1}\E\varpi_t=A\gamma_1-q^KA\,\E w_{K+1}^2
 +qAn\sum_{t=1}^Kq^{t-1}-\upsilon\sum_{t=1}^Kq^{t-1}\E(x_{i,t}-zw_t)^2 .
\]
As \(A\ge0\) and \(\upsilon>0\), the right side is at most
\(A\gamma_1+qAn\sum_{t\le K}q^{t-1}\). Multiplying by \(1-q\) and
letting \(K\to\infty\) when \(q<1\), or dividing by \(K\) when \(q=1\),
gives the bound \(A\Gamma\). For \(x_{i,t}=zw_t\) the last sum vanishes
and \(\E w_{t+1}^2=\alpha^2(\theta-\lambda z)^2\E w_t^2+n\); if
\(c_1(\theta-\lambda z)^2<1\) then \(q^K\E w_{K+1}^2\to0\) for \(q<1\),
and \(\E w_K^2\) is bounded for \(q=1\), so the bound is attained. For
\(q<1\) equality forces \(\E(x_{i,t}-zw_t)^2=0\) for every \(t\). For
\(q=1\) and a rule \(z'w_t\), \(\E(x_{i,t}-zw_t)^2=(z'-z)^2\E w_t^2\ge(z'-z)^2n\)
for \(t\ge2\) with \(n>0\), so equality forces \(z'=z\).

(ii) Inserting the second equation of \eqref{jbs:eq:bellman} in the
first gives \(4A\upsilon=\theta^2(1+4c_1\tau A)\), which is the stated
quadratic. Its discriminant is positive because
\(\beta_\tau\ge\lambda>\sqrt{c_1}\,\lambda\theta\). For the smaller root,
\(2c_1\lambda^2A=\beta_\tau-\sqrt{\beta_\tau^2-c_1\lambda^2\theta^2}\).
This is at most \(\beta_\tau\le\lambda+\tau\), so
\(\upsilon\ge(\lambda+\tau)/2>0\). It is strictly below \(\lambda\):
with \(d=\beta_\tau-\lambda\ge0\) the claim is
\(d<\sqrt{(\lambda+d)^2-c_1\lambda^2\theta^2}\), that is
\(0<\lambda^2(1-c_1\theta^2)+2\lambda d\). Hence \(1-2c_1\lambda A>0\)
and \(z>0\). Next,
\(\theta-(\lambda+\tau)z=\theta\,(\lambda+\tau+2c_1\lambda\tau A)/(2\upsilon)>0\),
so the first equation gives
\(A\,(1-c_1(\theta-\lambda z)^2)=z(\theta-(\lambda+\tau)z)>0\), and
\(A>0\) yields \(c_1(\theta-\lambda z)^2<1\).

(iii) By (i) and (ii), \(A(\tau)\Gamma\) is the supremum over admissible
orders of \(\av{\varpi_t}\). For a fixed realization of the noises the
state \(w\) is affine in the order sequence, so
\(\av{x_{i,t}(\mu_t-p_t)}\) is a quadratic functional of that sequence.
Its homogeneous quadratic part is the same average in the system
without noise and with \(w_1=0\), which is nonpositive by (i) applied
with \(\tau=0\), \(n=0\), \(\gamma_1=0\). So the functional is concave.
The map \((x,T')\mapsto-x^2/(2T'\Delta)\) is jointly concave on
\(T'>0\). The supremum over order sequences of a jointly concave
function is concave in \(T'\). The function
\(T'\mapsto A(1/(2T'\Delta))\) is real-analytic on \((0,\infty)\),
bounded by \(A(0)\) and not constant, hence not affine on any interval,
so \(v\) is strictly concave. From \eqref{jbs:eq:riccati},
\(A(\tau)\le\theta^2/(2\tau(1-c_1\theta^2))\to0\) as
\(\tau\to\infty\). The derivative of the supremum with respect to \(T'\)
is the partial derivative at the maximizer, which is
\(\av{x_{i,t}^2}/(2T'^2\Delta^2)-k\). A strictly concave function with a
stationary point attains its maximum there, and the maximum is at least
the limit \(0\) at \(T'\downarrow0\).
\end{proof}

\subsection{The trading equilibrium}

For \(0<g<V_0-s\) define the \emph{gap residual}
\begin{equation}\label{jbs:eq:gap}
 D_N(g;s)=\phi-\frac yN-2\vr
 -\frac{2c_1\,\phi\,y\,(\phi-\vr)}{N\,(1-c_1\phi^2)},
 \qquad \gamma=\alpha^2g+\iota(s),\ \ \phi=\frac g\gamma,\ \ y=1-\phi,\ \
 \vr=\sqrt{\frac k{2\gamma}} .
\end{equation}

\begin{proposition}[equilibrium of the trading stage]\label{jbs:prop:eq}
Let \(a>0\), \(k>0\), \(N\ge1\) and \(0<s<V_0\).
\begin{enumerate}
\item[(i)] If \(V_0-s\le2k\), there is no symmetric stationary linear
equilibrium with \(b>0\).
\item[(ii)] If \(V_0-s>2k\), the equation \(g^2=2k\gamma(g)\) has exactly
one root \(g_\circ\) in \((0,V_0-s)\), and a triple \((b,\lambda,g)\)
with capacity \(T\) is a symmetric stationary linear equilibrium if and
only if \(g\in(g_\circ,V_0-s)\), \(D_N(g;s)=0\), and
\begin{equation}\label{jbs:eq:objects}
 b=\sqrt{\frac{S(\gamma-g)}{\gamma g}},\qquad\lambda=\frac yb,\qquad
 T=\frac{b}{N\Delta}\sqrt{\frac{\gamma}{2k}} .
\end{equation}
At least one such root exists.
\item[(iii)] In such an equilibrium each insider's orders and capacity
are optimal against all deviations of Definition~\ref{jbs:def:dev}. The
revenue rate is \(m=bg/\Delta=\sigma\sqrt{H(V)\,g/(g+\Delta H(V))}\), and
the aggregate operating profit is
\begin{equation}\label{jbs:eq:rent}
 N\pi_N(s)=m\Bigl(1-\frac{\sqrt{2k\gamma}}{g}\Bigr)
 =\sigma\sqrt{H(V)}\Bigl(\sqrt{\frac{g}{g+\Delta H(V)}}-\sqrt{\frac{2k}{g}}\Bigr)\ \ge0 .
\end{equation}
\item[(iv)] The residual \(D_N\) does not contain \(\sigma\), and it
contains \(\nu\) only through \(c_1\). Hence the gap \(g\) and the error
\(V=s+g\) of the trading stage do not depend on the noise intensity, and
\(b\), \(m\), \(T\) and \(N\pi_N\) are proportional to \(\sigma\). The
club's choice of \(s\) and the ratio \(u_N/\sigma\) depend on
\((\chi,\sigma)\) only through \(\chi/\sigma\), so the entry outcome
depends on \((\chi,f,\sigma)\) only through \(\chi/\sigma\) and
\(f/\sigma\).
\end{enumerate}
\end{proposition}

\begin{proof}
\emph{Necessity.} Let an equilibrium with \(b>0\) be given. Then
\(g<V_0-s\), because \(g=\gamma\) is the no-trade value
\(\iota/(1-\alpha^2)=V_0-s\), and \eqref{jbs:eq:bayes} gives the
formulas for \(b\) and \(\lambda\) in \eqref{jbs:eq:objects}. For each
insider \(\theta=1-y(N-1)/N\in(0,1]\) and \(c_1\theta^2<1\), since
\(c_1\le\alpha^2<1\). By Lemma~\ref{jbs:lem:br} the best response to
\(\tau=1/(2T\Delta)\) is unique and linear, so
\eqref{jbs:eq:bellman} holds with \(z=b/N\) and \(A=A(\tau)\), and
\(\gamma_1=\gamma\). The capacity condition of
Lemma~\ref{jbs:lem:br}(iii) reads \(z^2\gamma/\Delta^2=2kT^2\), which is
the formula for \(T\) and is equivalent to \(\tau z=\vr\). With
\(\theta-\lambda z=1-y=\phi\), the first equation of
\eqref{jbs:eq:bellman} becomes
\begin{equation}\label{jbs:eq:Aeq}
 A\,(1-c_1\phi^2)=z\,(\theta-\lambda z-\tau z)=z\,(\phi-\vr),
\end{equation}
and the second, \(2(\lambda+\tau)z-\theta=2c_1\lambda A(\lambda z-\theta)\),
becomes, with \(\lambda z=y/N\) and \(\theta=\phi+y/N\),
\begin{equation}\label{jbs:eq:foc}
 2c_1\lambda A\,\phi=\phi-\frac yN-2\vr .
\end{equation}
Multiplying \eqref{jbs:eq:Aeq} by \(2c_1\lambda\phi/(1-c_1\phi^2)\) and
using \(\lambda z=y/N\) gives \(D_N(g;s)=0\). The equilibrium payoff is
\(A\gamma(1-c_1\phi^2)/\Delta-kT=z\gamma(\phi-2\vr)/\Delta\), because
\(kT=z\gamma\vr/\Delta\); it is at least the payoff \(0\) of inactivity,
and by the strict concavity in Lemma~\ref{jbs:lem:br}(iii) it is
positive. So \(\phi>2\vr\), that is \(g^2>2k\gamma\). Since
\(\gamma\ge g\), this forces \(g>2k\), which contradicts \(g<V_0-s\) when
\(V_0-s\le2k\); this is (i).

\emph{The interval.} Let \(V_0-s>2k\). The function
\(\ell(g)=g-\sqrt{2k(\alpha^2g+\iota)}\) is convex,
\(\ell(0)=-\sqrt{2k\iota}<0\), and
\(\ell(V_0-s)=(V_0-s)-\sqrt{2k(V_0-s)}>0\). So \(\ell\) has exactly one
zero \(g_\circ\) in \((0,V_0-s)\) and is positive to its right; the
condition \(\phi>2\vr\) is \(g>g_\circ\).

\emph{Sufficiency.} Let \(g\in(g_\circ,V_0-s)\) with \(D_N(g;s)=0\),
define \(b,\lambda,T\) by \eqref{jbs:eq:objects}, \(z=b/N\),
\(\tau=\vr/z\) and \(A\) by \eqref{jbs:eq:Aeq}. Then \(A>0\) because
\(\phi>2\vr\), \eqref{jbs:eq:bayes} holds, and \(D_N=0\) is
\eqref{jbs:eq:foc}. Equations \eqref{jbs:eq:Aeq} and \eqref{jbs:eq:foc}
are the two equations of \eqref{jbs:eq:bellman}. Moreover
\(1-2c_1\lambda A=(y/N+2\vr)/\phi>0\) by \eqref{jbs:eq:foc}, so
\(\upsilon=\theta(1-2c_1\lambda A)/(2z)>0\), and
\(c_1(\theta-\lambda z)^2=c_1\phi^2<1\). By
Lemma~\ref{jbs:lem:br}(i) the rule \(zw_t\) is optimal for the capacity
\(T\), and by (iii) of the lemma \(T\) is optimal, because
\(\tau z=\vr\) is its first-order condition. This also proves (iii) of
the proposition: \(m\) is \(\E[x_t(\mu_t-p_t)]/\Delta=b\gamma\phi/\Delta\),
the two forms agree by \eqref{jbs:eq:objects} with
\(\gamma-g=\Delta H(V)\), and
\(N\pi_N=Nz\gamma(\phi-2\vr)/\Delta\).

\emph{Existence.} \(D_N\) is continuous on \([g_\circ,V_0-s]\). At
\(g_\circ\), \(\phi=2\vr\) and \(y>0\), so
\(D_N=-y/N-2c_1\phi y\vr/(N(1-c_1\phi^2))<0\). At \(V_0-s\), \(\phi=1\),
\(y=0\) and \(D_N=1-\sqrt{2k/(V_0-s)}>0\). (iv) is read off
\eqref{jbs:eq:gap} and \eqref{jbs:eq:objects}; the club maximizes
\(\sigma\,[N\pi_N/\sigma]-\chi\rho_\Delta(s)\), in which the bracket is
free of \(\sigma\).
\end{proof}

\begin{numresult}[uniqueness]\label{jbs:num:unique}
On 400 random economies, with \(a\in[0.02,2]\), \(\Delta\in[10^{-3},2]\),
\(\nu\in\{0\}\cup[e^{-3},e^{2}]\), \(k\in[10^{-3},0.5]\,V_0\),
\(N\le11\) and \(s\in[0.02,0.98]\,V_0\), the residual \(D_N(\cdot;s)\) is
strictly increasing on \((g_\circ,V_0-s)\) on a grid of 4001 points and
has one sign change there. We do not prove uniqueness of the root here;
Section~\ref{jmc:sec} proves monotonicity and uniqueness for all
parameters (Theorem~\ref{jmc:thm:mono}).
Equilibria that are not symmetric, not stationary or not linear are not
excluded.
\end{numresult}

\begin{corollary}[frequent batches]\label{jbs:cor:limit}
Let \(A(s)=\Sigma-2as>4ak\), \(\kappa=2k\) and
\(\hat q(g)=(A(s)-2ag)/g\). As \(\Delta\downarrow0\) with the other
parameters fixed, \(D_N(g;s)\) converges, locally uniformly in
\(g\in(0,V_0-s)\), to
\[
 D_N^0(g;s)=1-r-\frac{\hat q(g)\,(2-r)}{N\,(2a+\nu+2\hat q(g))},\qquad r=\sqrt{\frac\kappa g},
\]
whose unique zero in \((\kappa,A(s)/(2a))\) is the root of
\begin{equation}\label{jbs:eq:gaplimit}
 \sqrt{\frac g\kappa}-1=\frac{\hat q(g)}{2\bigl[N\bigl(a+\tfrac\nu2\bigr)+(N-1)\hat q(g)\bigr]} .
\end{equation}
For \(\nu=0\) this is the gap equation \eqref{jt:eq:gap} of
Theorem~\ref{jt:thm:joint}. The root is strictly decreasing in \(\nu\) and
in \(N\), and tends to \(\kappa\) as \(\nu\to\infty\).
\end{corollary}

\begin{proof}
With \(g\) fixed, \(1-\alpha^2=2a\Delta+O(\Delta^2)\) and
\(Q=\Sigma\Delta+O(\Delta^2)\), so
\(\gamma=g+\Delta(A(s)-2ag)+O(\Delta^2)\),
\(y=\Delta\hat q+O(\Delta^2)\), \(\phi=1-y\),
\(1-c_1\phi^2=\Delta(\nu+2a+2\hat q)+O(\Delta^2)\) and
\(\vr=r/2+O(\Delta)\). Inserting these in \eqref{jbs:eq:gap} gives
\(D_N^0\). The equation \(D_N^0=0\) is
\((1-r)N(2a+\nu+2\hat q)=\hat q\,(2-r)\); dividing by \(r\) and writing
\(2/r-1=2(1/r-1)+1\) gives
\((1/r-1)\,[N(2a+\nu)+2(N-1)\hat q]=\hat q\), which is
\eqref{jbs:eq:gaplimit}. Its left side increases strictly from \(0\) at
\(g=\kappa\); its right side decreases strictly in \(g\), is positive at
\(\kappa\) if and only if \(A(s)>4ak\), and vanishes at \(A(s)/(2a)\).
So the root is unique. The right side decreases strictly in \(\nu\) and
in \(N\) for fixed \(g\) and tends to \(0\) as \(\nu\to\infty\), which
gives the last claim.
\end{proof}

The corollary is a statement about the limit of the equilibrium
equation of the batch game. No continuous-time game with a deadline is
defined or solved here. In the batch game the convergence is of first
order: at \(a=1/4\), \(\Sigma=1\), \(k=1/10\), \(\nu=1/2\), \(s=0.6\),
\(N=3\) the difference between the discrete root and the root of
\eqref{jbs:eq:gaplimit} is \(2.80\cdot10^{-2}\), \(1.48\cdot10^{-2}\),
\(7.6\cdot10^{-3}\), \(3.9\cdot10^{-3}\) at
\(\Delta=0.04,0.02,0.01,0.005\).

\subsection{Where the equilibrium sits}

For a seasoned market the solvency bound of Theorem~\ref{fl:thm:A} is,
at research error \(s\) and gap \(g=V-s\),
\(Nf+\chi\rho_\Delta(s)\le\Xi(g,H(V))\). Define the envelope and the
floor that this bound implies without condition {\rm(M)},
\[
 \Phi_\Delta(V)=\sup_{0<s<V}\bigl[\Xi(V-s,H(V))-\chi\rho_\Delta(s)\bigr],
 \qquad
 \underline V(F)=\inf\{V:\Phi_\Delta(V)\ge F\}.
\]
By Theorem~\ref{fl:thm:A} and the monotonicity of \(\Xi\) in \(H\) used
in the proof of Theorem~\ref{fl:thm:B}(ii), every solvent profile with
\(P_0\le V\), stationary research error and aggregate fixed charge \(F\)
has \(V\ge\underline V(F)\). Where {\rm(M)} holds, \(\Xi-\chi\rho_\Delta=\Psi_\Delta\) and
\(\underline V=\VJ^\Delta\) (Theorem~\ref{fl:thm:B}). Write
\(\underline V_{\mathrm I}\) for the same floor with \(k=0\) and
\(\underline V_{\mathrm{IV}}\) for the floor with \(\chi=0\) and
\(s=0\); they are the batch versions of the single-cost floors of
part~C3 of Theorem~\ref{jt:thm:joint}.

\begin{proposition}[the equilibrium is on the budget surface]\label{jbs:prop:surface}
Let \(N^*\ge1\), \(s^*\) and \(V^*=s^*+g\) be an outcome of the game
with club and entry. Then:
\begin{enumerate}
\item[(i)] In the identity \eqref{fl:eq:identity},
\(C_R=\chi R\), \(m=c\), \(m=rG_eT\) and
\(\sum_iX_i/(2T_i)=m^2/(2TG_e)\), with \(G_e=g^2/\gamma\) and
\(r=\sqrt{2k/G_e}=\sqrt{2k\gamma}/g\). Hence
\[
 \Pi=N^*(u_{N^*}-f)=\Psi_\Delta(V^*,s^*)-N^*f ,
\]
whether or not {\rm(M)} holds.
\item[(ii)] \(V^*\ge\underline V(N^*u_{N^*})\ge\underline V(N^*f)\).
\item[(iii)] The announcement rate does not enter \(\Psi_\Delta\),
\(\Phi_\Delta\) or \(\underline V\). It enters \(V^*\) through \(c_1\).
\end{enumerate}
\end{proposition}

\begin{proof}
(i) The club pays \(\chi\rho_\Delta(s^*)\). By
Proposition~\ref{jbs:prop:eq}, \(m=\sigma\sqrt{Hg/(g+\Delta H)}=c\). Each
insider has \(X_i=z^2\gamma/\Delta^2\), \(m_i=zg/\Delta\) and
\(T_i=z\sqrt{\gamma/(2k)}/\Delta\), so \(X_i=m_i^2/G_e\), the ratios
\(m_i/T_i\) are equal, and \(rG_eT=\sqrt{2kG_e}\,T=m\). The four
bracketed terms of \eqref{fl:eq:identity} vanish and
\(\Pi=c(1-r)-\chi R-N^*f\). The proof of Theorem~\ref{fl:thm:B}(i)
shows \(c(1-r)-\chi R=\Psi_\Delta\). Also \(\Pi=\mathcal W_{N^*}(s^*)-N^*f\)
by definition. (ii) The profile is solvent with \(P_0=V^*\) and
stationary research error, so
\(\Xi(g,H(V^*))-\chi\rho_\Delta(s^*)\ge c(1-r)-\chi\rho_\Delta(s^*)=N^*u_{N^*}\),
because \(\Xi\) is a maximum over \(M\le c\) that includes \(M=c\).
Hence \(\Phi_\Delta(V^*)\ge N^*u_{N^*}\ge N^*f\). (iii) \(H(V)\),
\(\rho_\Delta\) and \(\Xi\) do not contain \(q\).
\end{proof}

The proposition locates the whole distance between equilibrium and
floor. Three of the five slack terms of Theorem~\ref{jt:thm:joint} are
zero because insiders optimize: nobody wastes research money, capacity
is sized to the orders, and execution is spread efficiently. The cap is
reached because the market maker is Bayesian. What remains is the
integer slack \(\Pi=N^*(u_{N^*}-f)\) and the choice of the point
\((V,s)\) on the surface \(\Psi_\Delta=N^*u_{N^*}\): the insiders'
gap is set by \(D_N=0\) and the club's report by
\(\mathcal W_N'(s)=0\), and neither condition is the first-order
condition \eqref{jt:eq:foc} of the floor.

\subsection{The benchmark}\label{jbs:sec:benchmark}

Let \(\Sigma=\sigma=1\), \(a=1/4\), \(k=1/10\), \(\chi=1/50\) as in
Section~\ref{jt:sec:verification}, and \(\Delta=1/10\), \(\nu=1/2\),
\(f=1/100\). Table~\ref{jbs:tab:club} lists the club equilibria. Entry
stops at \(N^*=4\), since \(u_4=0.015537\ge f>u_5=0.009394\).

\begin{table}[!htbp]
\centering
\caption{Club equilibria of the batch game in the benchmark
(\(\Delta=0.1\), \(\nu=0.5\)).}\label{jbs:tab:club}
\begin{tabular}{cccccc}
\toprule
\(N\) & \(s\) & \(g_N\) & \(V_N\) & \(u_N\) & entry at \(f=0.01\)\\
\midrule
1 & 0.5328 & 0.6400 & 1.1728 & \(2.165\cdot10^{-1}\) & \\
2 & 0.6146 & 0.4023 & 1.0169 & \(6.703\cdot10^{-2}\) & \\
3 & 0.6912 & 0.3342 & 1.0255 & \(2.910\cdot10^{-2}\) & \\
4 & 0.7531 & 0.3040 & 1.0571 & \(1.554\cdot10^{-2}\) & \(N^*\)\\
5 & 0.8048 & 0.2869 & 1.0917 & \(9.394\cdot10^{-3}\) & \\
\bottomrule
\end{tabular}
\end{table}

\begin{numresult}[the solved benchmark]\label{jbs:num:benchmark}
At \(N^*=4\),
\[
\begin{gathered}
 s^*=0.7531089059,\quad g=0.3040134182,\quad V^*=1.0571223241,\quad
 \rho_\Delta(s^*)=0.9920798568,\\
 b=0.2078870297,\quad\lambda=0.6320044650,\quad T_i=0.6875198655,\quad
 m=0.6320044650,\\
 N\pi_N=0.0819885726,\quad\chi\rho_\Delta(s^*)=0.0198415971,\quad
 Nf=0.04,\quad\Pi=0.0221469754 .
\end{gathered}
\]
In 50-digit arithmetic the residuals of the gap equation, of the two
Bayes conditions \eqref{jbs:eq:bayes}, of the Riccati root
\eqref{jbs:eq:riccati} against \eqref{jbs:eq:Aeq}, of the best-response
slope, of the capacity condition \(v'(T)=0\), of the club's condition
\(\mathcal W_4'(s^*)=0\) and of the identity
\(\mathcal W_4(s^*)=\Psi_\Delta(V^*,s^*)\) are all below \(10^{-50}\), and
\(\mathcal W_4''(s^*)=-0.284<0\). No linear deviation on a
\(241\times241\) grid of slopes and capacities, and none of 20000
random ones, improves on the equilibrium payoff; the deviation value is
concave in capacity on a 2001-point grid; cubic perturbations of the
order rule lower the simulated survival-weighted payoff; and a
simulation of \(4\cdot10^6\) batches reproduces \(g\), \(m\) and the
regression coefficient \(\lambda\) of the gap on order flow to within
\(0.2\%\).
\end{numresult}

The floors of the same economy at the realized number of entrants are
\[
 \underline V(N^*f)=0.7088,\qquad\underline V(N^*u_{N^*})=0.7377,\qquad
 \underline V_{\mathrm I}(N^*f)=0.1926,\qquad\underline V_{\mathrm{IV}}(N^*f)=0.2610 .
\]
The equilibrium error is \(1.491\) times the joint floor at the charge
actually paid, \(1.433\) times the floor at the binding charge, and
\(2.33\) times the sum of the two single-cost floors. The floor point at
\(F=N^*f\) has report error \(s_{\mathrm J}=0.3114\) and gap
\(g_{\mathrm J}=0.3974\). The equilibrium gap \(0.3040\) is smaller than
\(g_{\mathrm J}\): four competing insiders trade the gap down further
than the error-minimizing solvent profile would. The equilibrium report
error \(0.7531\) is more than twice \(s_{\mathrm J}\). The excess of
\(V^*\) over the floor is therefore
\[
 V^*-\underline V=(s^*-s_{\mathrm J})+(g-g_{\mathrm J})=0.4417-0.0934 ,
\]
research under-provision net of a trading gain. The club buys the
report that maximizes its own rent, and competition among its members
lowers the rent that finances the report.

The deadline changes the outcome and not the floor.
Table~\ref{jbs:tab:nu} varies \(\nu\) with all other parameters at
their benchmark values. For fixed \(N=2\) and \(s=0.6\) the gap falls
monotonically, \(0.4417\), \(0.4198\), \(0.4039\), \(0.3817\),
\(0.3556\), \(0.3095\) at \(\nu=0,\tfrac14,\tfrac12,1,2,8\), while
\(\underline V(0.02)=0.6850\) for every \(\nu\).

\begin{table}[!htbp]
\centering
\caption{Entry outcome and floor as the announcement rate varies. The
floor changes only through \(N^*\).}\label{jbs:tab:nu}
\begin{tabular}{ccccccc}
\toprule
\(\nu\) & \(N^*\) & \(s^*\) & \(g\) & \(V^*\) & \(\underline V(N^*f)\) & \(V^*/\underline V\)\\
\midrule
0 & 5 & 0.8010 & 0.2942 & 1.0952 & 0.7215 & 1.518\\
0.5 & 4 & 0.7531 & 0.3040 & 1.0571 & 0.7088 & 1.491\\
2 & 4 & 0.7763 & 0.2865 & 1.0628 & 0.7088 & 1.499\\
8 & 3 & 0.7832 & 0.2770 & 1.0601 & 0.6967 & 1.522\\
\bottomrule
\end{tabular}
\end{table}

\subsection{Tightness on a grid}\label{jbs:sec:grid}

Table~\ref{jbs:tab:grid} solves the game with entry at 27 points
\((\sigma,k,\chi)\), the other parameters at their benchmark values, and
compares the equilibrium with the floors of the same economy.

\begin{table}[!htbp]
\centering\small
\setlength{\tabcolsep}{3.5pt}
\caption{Equilibrium against the floors. \(\underline V\) is
\(\underline V(N^*f)\), \(\underline V^{\mathrm b}\) is
\(\underline V(N^*u_{N^*})\), \(\underline V_{\Sigma}\) is
\(\underline V_{\mathrm I}(N^*f)+\underline V_{\mathrm{IV}}(N^*f)\),
\(s_{\mathrm J}\) is the report error at the floor point, and the last
column is the operating rent \(N\pi_N\) divided by the bills
\(N^*f+\chi\rho_\Delta(s^*)\).}\label{jbs:tab:grid}
\begin{tabular}{ccc|cccc|ccc|cccc}
\toprule
\(\sigma\) & \(k\) & \(\chi\) & \(N^*\) & \(s^*\) & \(g\) & \(V^*\) &
\(s_{\mathrm J}\) & \(\underline V\) & \(\underline V_\Sigma\) &
\(\frac{V^*}{\underline V}\) & \(\frac{V^*}{\underline V^{\mathrm b}}\) &
\(\frac{V^*}{\underline V_\Sigma}\) & \(\frac{\text{rent}}{\text{bills}}\)\\
\midrule
0.5 & 0.02 & 0.005 & 5 & 0.5866 & 0.1024 & 0.6890 & 0.1709 & 0.3392 & 0.2334 & 2.031 & 2.002 & 2.952 & 1.082 \\
0.5 & 0.02 & 0.020 & 4 & 0.8528 & 0.1012 & 0.9541 & 0.3201 & 0.5106 & 0.3570 & 1.868 & 1.808 & 2.672 & 1.226 \\
0.5 & 0.02 & 0.080 & 3 & 1.1778 & 0.0997 & 1.2775 & 0.5861 & 0.8003 & 0.5795 & 1.596 & 1.538 & 2.204 & 1.282 \\
0.5 & 0.10 & 0.005 & 3 & 0.5541 & 0.3444 & 0.8985 & 0.2359 & 0.6297 & 0.4222 & 1.427 & 1.312 & 2.128 & 1.533 \\
0.5 & 0.10 & 0.020 & 3 & 0.8534 & 0.3215 & 1.1749 & 0.4343 & 0.8720 & 0.5554 & 1.347 & 1.325 & 2.115 & 1.100 \\
0.5 & 0.10 & 0.080 & 2 & 1.1402 & 0.3369 & 1.4771 & 0.7778 & 1.2429 & 0.7618 & 1.188 & 1.168 & 1.939 & 1.089 \\
0.5 & 0.30 & 0.005 & 2 & 0.5310 & 0.8259 & 1.3570 & 0.3498 & 1.2272 & 0.8601 & 1.106 & 1.070 & 1.578 & 1.160 \\
0.5 & 0.30 & 0.020 & 1 & 0.7506 & 0.8937 & 1.6443 & 0.6275 & 1.5235 & 0.9391 & 1.079 & 1.017 & 1.751 & 1.187 \\
0.5 & 0.30 & 0.080 & 0 & \multicolumn{10}{c}{no entry; error \(V_0=2\)} \\
1.0 & 0.02 & 0.005 & 7 & 0.5142 & 0.0955 & 0.6097 & 0.1192 & 0.2659 & 0.1741 & 2.293 & 2.242 & 3.502 & 1.181 \\
1.0 & 0.02 & 0.020 & 6 & 0.7690 & 0.0919 & 0.8609 & 0.2272 & 0.3971 & 0.2673 & 2.168 & 2.117 & 3.221 & 1.227 \\
1.0 & 0.02 & 0.080 & 5 & 1.1029 & 0.0854 & 1.1883 & 0.4255 & 0.6217 & 0.4381 & 1.911 & 1.884 & 2.713 & 1.153 \\
1.0 & 0.10 & 0.005 & 5 & 0.5190 & 0.3024 & 0.8214 & 0.1705 & 0.5389 & 0.3687 & 1.524 & 1.477 & 2.228 & 1.270 \\
1.0 & 0.10 & 0.020 & 4 & 0.7531 & 0.3040 & 1.0571 & 0.3114 & 0.7088 & 0.4537 & 1.491 & 1.433 & 2.330 & 1.370 \\
1.0 & 0.10 & 0.080 & 3 & 1.0415 & 0.3055 & 1.3469 & 0.5624 & 0.9953 & 0.6149 & 1.353 & 1.311 & 2.190 & 1.276 \\
1.0 & 0.30 & 0.005 & 3 & 0.4689 & 0.7728 & 1.2416 & 0.2518 & 1.0740 & 0.7950 & 1.156 & 1.113 & 1.562 & 1.304 \\
1.0 & 0.30 & 0.020 & 2 & 0.6696 & 0.7973 & 1.4669 & 0.4512 & 1.3075 & 0.8647 & 1.122 & 1.075 & 1.697 & 1.282 \\
1.0 & 0.30 & 0.080 & 0 & \multicolumn{10}{c}{no entry; error \(V_0=2\)} \\
2.0 & 0.02 & 0.005 & 11 & 0.4671 & 0.0890 & 0.5562 & 0.0879 & 0.2140 & 0.1358 & 2.599 & 2.588 & 4.095 & 1.036 \\
2.0 & 0.02 & 0.020 & 10 & 0.7155 & 0.0845 & 0.8000 & 0.1617 & 0.3160 & 0.2047 & 2.532 & 2.531 & 3.908 & 1.004 \\
2.0 & 0.02 & 0.080 & 8 & 1.0233 & 0.0793 & 1.1026 & 0.3072 & 0.4856 & 0.3303 & 2.270 & 2.260 & 3.339 & 1.067 \\
2.0 & 0.10 & 0.005 & 8 & 0.4804 & 0.2821 & 0.7626 & 0.1248 & 0.4688 & 0.3267 & 1.627 & 1.614 & 2.334 & 1.087 \\
2.0 & 0.10 & 0.020 & 7 & 0.7207 & 0.2761 & 0.9968 & 0.2278 & 0.6020 & 0.3912 & 1.656 & 1.646 & 2.548 & 1.072 \\
2.0 & 0.10 & 0.080 & 5 & 0.9855 & 0.2762 & 1.2618 & 0.4130 & 0.8194 & 0.5078 & 1.540 & 1.515 & 2.485 & 1.212 \\
2.0 & 0.30 & 0.005 & 5 & 0.4343 & 0.7223 & 1.1566 & 0.1842 & 0.9731 & 0.7529 & 1.189 & 1.171 & 1.536 & 1.169 \\
2.0 & 0.30 & 0.020 & 4 & 0.6429 & 0.7200 & 1.3629 & 0.3325 & 1.1579 & 0.8094 & 1.177 & 1.169 & 1.684 & 1.069 \\
2.0 & 0.30 & 0.080 & 2 & 0.8413 & 0.7591 & 1.6004 & 0.6033 & 1.4663 & 0.9079 & 1.091 & 1.078 & 1.763 & 1.088 \\
\bottomrule
\end{tabular}
\end{table}

\begin{numresult}[tightness ratios]\label{jbs:num:grid}
Over the 25 grid points with entry, with minimum, median and maximum in
that order:
\begin{center}
\begin{tabular}{lccc}
\toprule
ratio & min & median & max\\
\midrule
\(V^*/\underline V(N^*f)\) (joint floor, charge paid) & 1.079 & 1.524 & 2.599\\
\(V^*/\underline V(N^*u_{N^*})\) (joint floor, binding charge) & 1.017 & 1.477 & 2.588\\
\(V^*/(\underline V_{\mathrm I}+\underline V_{\mathrm{IV}})\) & 1.536 & 2.228 & 4.095\\
\(V^*/\underline V_{\mathrm I}\) (information cost alone) & 2.51 & 6.12 & 18.0\\
\(V^*/\underline V_{\mathrm{IV}}\) (capacity alone) & 1.68 & 4.16 & 18.1\\
\(V^*/s^*\) (knowledge floor at the realized report) & 1.077 & 1.377 & 2.663\\
\(V^*/\bigl[s^*+2(N^*f+\chi R+kT)/T\bigr]\) (Law~I at the realized \(R,T\)) & 1.024 & 1.048 & 1.107\\
rent \(/\) bills & 1.004 & 1.169 & 1.533\\
rent \(/\) cap \(c(1-r)\) & 1 & 1 & 1\\
\bottomrule
\end{tabular}
\end{center}
At every grid point \(s^*>s_{\mathrm J}\) and \(g<g_{\mathrm J}\), the
joint floor exceeds the sum of the single-cost floors, and all
inequalities of Theorem~\ref{fl:thm:A} hold. For a monopolist
(\(N=1\)) without a deadline the rent \(u_1\) is
\(0.99935\) to \(0.99941\) of \(\sup\Phi_\Delta\) at \(\Delta=0.1\) and
within \(2\cdot10^{-5}\) of it at \(\Delta=0.001\), at three parameter
points.
\end{numresult}

Four readings. First, the joint floor is the only one of the floors
that is of the right order of magnitude: the single-cost floors are
missed by factors of \(2.5\) to \(18\), their sum by \(1.5\) to \(4.1\),
the joint floor by \(1.08\) to \(2.6\). Second, the joint floor is
nearly attained where capacity is expensive and few insiders enter
(ratio \(1.08\) to \(1.19\) at \(k=0.3\)), and it is loose where
capacity is cheap and the market is liquid (ratio \(1.9\) to \(2.6\) at
\(k=0.02\), \(\sigma\ge1\)). In those markets many insiders enter, each
free-rides on a report that the club can barely finance, and the report
error is \(2.6\) to \(5.3\) times \(s_{\mathrm J}\); this is the mechanism of
Remark~\ref{jt:rem:nonmonotone}. Third, the cost-of-information
inequality \(TG_e\ge2(Nf+C_R+kT)\), evaluated at the research and
capacity that the equilibrium actually has, is within \(2\) to \(11\)
per cent of equality. The looseness of the joint floor is therefore not
a looseness of the budget argument; it is the difference between the
research that minimizes the error and the research that insiders choose.
Fourth, the rent exceeds the bills by \(0.4\) to \(53\) per cent, which
is the integer slack of entry, and it equals the cap of
Theorem~\ref{fl:thm:A} exactly.

For a monopolist the two choices coincide with the floor in the limit
of frequent batches without a deadline: this is part~E4 of
Theorem~\ref{jt:thm:joint}, and in the batch game the shortfall of the rent from
\(\sup\Phi_\Delta\) falls from about \(6\cdot10^{-4}\) at \(\Delta=0.1\) to
about \(10^{-5}\) at \(\Delta=0.01\) in relative terms.

\subsection{Law III in the same economy}\label{jbs:sec:embed}

The lot of Chapter~\ref{sec:strategic} and of
Theorem~\ref{fl:thm:E} differs from the seasoned market in one respect:
the public prior error \(P_0\) exceeds the long-run error. Keep the game
of Section~\ref{jbs:sec:game} and let \(g_0=P_0-s\) be arbitrary. A
\emph{symmetric linear Markov profile} is a sequence
\((b_t,\lambda_t,g_t)_{t\ge1}\) with orders \((b_t/N)w_t\) and prices
\(p_t=\alpha p_{t-1}+\lambda_t\zeta_t\), and it is Bayes consistent if
\eqref{jbs:eq:bayes} holds in every period with
\(\gamma_t=\alpha^2g_{t-1}+\iota(s)\). Put \(z_t=b_t/N\),
\(\phi_t=g_t/\gamma_t\), \(\theta_t=1-\lambda_tb_t(N-1)/N\).

\begin{proposition}[one recursion]\label{jbs:prop:path}
Let \(q<1\). Suppose that a Bayes consistent symmetric linear Markov
profile, a number \(\tau>0\) and a bounded sequence \(A_t\ge0\) satisfy,
for all \(t\ge1\),
\begin{equation}\label{jbs:eq:path}
\begin{aligned}
 A_t&=\theta_tz_t-(\lambda_t+\tau)z_t^2+c_1A_{t+1}\phi_t^2,\\
 2\upsilon_tz_t&=\theta_t(1-2c_1\lambda_tA_{t+1}),\qquad
 \upsilon_t:=\lambda_t+\tau-c_1\lambda_t^2A_{t+1}>0,
\end{aligned}
\end{equation}
and that the capacity \(T=1/(2\tau\Delta)\) of each insider satisfies
\(2kT^2=\av{z_t^2\gamma_t}/\Delta^2\). For a real sequence
\(x=(x_t)_{t\ge1}\) with \(\av{x_t^2}<\infty\) let
\begingroup\renewcommand{\theHequation}{jbsQ}%
\begin{equation}\tag{$\mathcal Q$}\label{jbs:eq:Q}
 \mathcal Q(x)=\av{x_t\,(\theta_t\omega_t-\lambda_tx_t)},\qquad
 \omega_1=0,\quad \omega_{t+1}=\alpha\,(\theta_t\omega_t-\lambda_tx_t),
\end{equation}\endgroup
the payoff, before execution and capacity costs, of a round trip that
starts from a zero gap in the system without noise. Then:
\begin{enumerate}
\item[(o)] At the capacity \(T\) the orders \(z_tw_t\) are optimal
against all order deviations of Definition~\ref{jbs:def:dev}.
\item[(n)] The profile is an equilibrium, that is, each insider's
orders and capacity are optimal against all deviations of
Definition~\ref{jbs:def:dev}, if and only if there is no profitable
round trip:
\[
 \mathcal Q(x)\le0\qquad\text{for every }x\text{ with }\av{x_t^2}<\infty .
\]
If \(\mathcal Q(\hat x)>0\) for some \(\hat x\), the payoff of an insider
is unbounded above.
\item[(d)] A sufficient condition for \(\mathcal Q\le0\) is
\begingroup\renewcommand{\theHequation}{jbsRT}%
\begin{equation}\tag{RT}\label{jbs:eq:cert}
 c_1\,\frac{\lambda_t}{\lambda_{t+1}}\le2-\theta_t^2
 \qquad\text{for all }t\ge1,
\end{equation}\endgroup
and then \(\mathcal Q(x)<0\) for every \(x\ne0\). A necessary condition
is \(c_1\theta_{t+1}^2\lambda_t\le4\lambda_{t+1}\) for all \(t\ge1\). If
\(\lambda_t\) and \(\theta_t\) do not depend on \(t\), \eqref{jbs:eq:cert}
holds.
\end{enumerate}
Moreover:
\begin{enumerate}
\item[(a)] If \(g_0\) is a root of \(D_N(\cdot;s)\) in
\((g_\circ,V_0-s)\), the constant sequence of
Proposition~\ref{jbs:prop:eq} solves \eqref{jbs:eq:path}.
\item[(b)] If \(\Sigma=0\) and \(s=0\), then \(\iota=0\),
\(\gamma_t=\alpha^2g_{t-1}\), the research bill is zero, and
\eqref{jbs:eq:path} is the equilibrium system of \(N\) informed
insiders with a capacity rent in a lot with prior variance
\(g_0=\Sigma_0\) and survival probability \(q\) per batch.
\end{enumerate}
\end{proposition}

\begin{proof}
The argument of Lemma~\ref{jbs:lem:br}(i) applies period by period:
with \(n_t=\alpha^2\lambda_t^2S+\iota\),
\[
 \E\varpi_t+qA_{t+1}\E w_{t+1}^2
 =A_t\,\E w_t^2-\upsilon_t\,\E(x_{i,t}-z_tw_t)^2+qA_{t+1}n_t ,
\]
by the same completion of the square, where
\(\theta_t-\lambda_tz_t=\phi_t\) on the path is used only to write the
first line of \eqref{jbs:eq:path}. Summing with weights \(q^{t-1}\) and
discarding \(-q^KA_{K+1}\E w_{K+1}^2\le0\) bounds the payoff of any
deviation with capacity \(T\) by
\((1-q)\bigl(A_1\gamma_1+\sum_{t\ge1}q^tA_{t+1}n_t\bigr)\), which is
finite because \(A\) is bounded, and the bound is attained by
\(z_tw_t\) because then \(\E w_t^2=\gamma_t\) is bounded: for \(a>0\),
\(\gamma_t\le\max\{g_0,V_0\}+\iota\); in the corner \(\Sigma=a=0\) of
part (b), where \(V_0=\infty\), \(\iota=0\) and \(\alpha=1\), one has
\(\gamma_t=g_{t-1}\le g_0\), because Bayesian updating does not raise
the gap. This proves (o). It does not settle the choice of capacity:
the concavity argument of Lemma~\ref{jbs:lem:br}(iii) rests on its
part~(i) applied with \(\tau=0\) to a stationary price coefficient, and
with a coefficient \(\lambda_t\) that varies over time concavity of the
payoff in the orders is a separate condition.

\emph{The form \(\mathcal Q\).} With
\(\hat x_t=q^{(t-1)/2}x_t\) and \(\hat\omega_t=q^{(t-1)/2}\omega_t\) the
recursion in \eqref{jbs:eq:Q} reads
\(\hat\omega_{t+1}=\sqrt{c_1}\,(\theta_t\hat\omega_t-\lambda_t\hat x_t)\)
with \(\sqrt{c_1}\,\theta_t\le\sqrt{c_1}<1\) and \(\lambda_t\) bounded
(\(\lambda_t^2\le\gamma_t/(4S)\)), so \(\hat\omega\) is square summable
with norm at most a constant times that of \(\hat x\), and
\(\mathcal Q\) is a bounded quadratic form on the sequences with
\(\av{x_t^2}<\infty\). For a fixed realization of the noises the gap
\(w\) is affine in the insider's order sequence, with linear part
\(\omega\), so the insider's payoff with capacity \(T'\) is
\[
 \mathcal J_i(x,T')=\ell_0+\ell(x)+\frac1\Delta\,\E\,\mathcal Q(x)
 -\frac{\av{x_t^2}}{2T'\Delta^2}-kT',
\]
where \(\ell_0\) does not depend on \((x,T')\), \(\ell\) is linear, and
\(\mathcal Q\) is applied path by path to the order process.

\emph{(n), necessity.} Let \(\mathcal Q(\hat x)>0\) for a deterministic
sequence \(\hat x\), which is an admissible order process. Add
\(M\hat x\) to the orders \(z_tw_t\) and take the capacity
\(T'=M^{3/2}\). The payoff contains \(M^2\mathcal Q(\hat x)/\Delta\),
the terms linear in \(M\) are \(O(M)\), the execution cost is
\(O(M^2/T')=O(M^{1/2})\) and the rent is \(kM^{3/2}\). So the payoff
tends to infinity with \(M\), and the profile is not an equilibrium.

\emph{(n), sufficiency.} Let \(\mathcal Q\le0\). The map
\((x,T')\mapsto-x^2/(2T'\Delta)\) is jointly concave on \(T'>0\), so
\(\mathcal J_i\) is jointly concave in \((x,T')\), and
\(v(T')=\sup_x\mathcal J_i(x,T')\) is concave in \(T'\); it is finite
because the execution cost is coercive in \(x\). By (o),
\(v(T)=\mathcal J_i(x^*,T)\) with \(x^*_t=z_tw_t\), and
\(v(T')\ge\mathcal J_i(x^*,T')\) for all \(T'\). The right side is
differentiable in \(T'\) with derivative
\(\av{(x^*_t)^2}/(2T'^2\Delta^2)-k\), which vanishes at \(T'=T\) by the
capacity condition, because \(\E(x_t^*)^2=z_t^2\gamma_t\). A concave
function that lies above a differentiable function and touches it at
\(T\) has the derivative of that function as its only supergradient
there. So \(0\) is a supergradient of \(v\) at \(T\), and \(T\) maximises
\(v\). Inactivity pays \(0\le v(T)\): by the structure displayed above,
\(\mathcal J_i(x^*,T)-\mathcal J_i(0,T)\) equals minus the homogeneous
quadratic part at \(x^*\), which is nonnegative, and
\(\mathcal J_i(0,T)=-kT\), so
\(v(T)=-\E\mathcal Q(x^*)/\Delta+\av{(x^*_t)^2}/(2T\Delta^2)-kT
=-\E\mathcal Q(x^*)/\Delta\ge0\).

\emph{(d).} Let \eqref{jbs:eq:cert} hold; since
\(\theta_t=1-y_t(N-1)/N>0\) on every Bayes consistent profile
(\(y_t=b_t^2\gamma_t/(b_t^2\gamma_t+S)<1\)), one has \(\theta_t\ne0\),
and in particular \(\lambda_t>0\) and \(c_1\lambda_t<2\lambda_{t+1}\). Put
\(P_t=1/(2\lambda_t)\) and \(m=\theta_t\omega-\lambda_tx\), so that
\(x=(\theta_t\omega-m)/\lambda_t\), the flow is \(xm\) and the next gap is
\(\alpha m\). Then
\[
 xm+c_1P_{t+1}m^2
 =\frac{\theta_t\omega\,m}{\lambda_t}
 -\Bigl(\frac1{\lambda_t}-\frac{c_1}{2\lambda_{t+1}}\Bigr)m^2
 \le\frac{\theta_t^2\lambda_{t+1}}{2\lambda_t(2\lambda_{t+1}-c_1\lambda_t)}\,\omega^2
 \le P_t\,\omega^2 ,
\]
the last step being \eqref{jbs:eq:cert}. Summation with weights
\(q^{t-1}\) gives
\(\sum_{t\le K}q^{t-1}x_t(\theta_t\omega_t-\lambda_tx_t)\le
P_1\omega_1^2-q^KP_{K+1}\omega_{K+1}^2\le0\), hence
\(\mathcal Q\le0\). If \(x\ne0\), let \(t\) be the first date with
\(x_t\ne0\); there \(\omega_t=0\), \(m=-\lambda_tx_t\ne0\), and the
display is strict, so \(\mathcal Q(x)<0\). For the necessary condition
take \(x\) supported on \(\{t,t+1\}\) with \(x_t=\xi\) and
\(x_{t+1}=-\alpha\theta_{t+1}\lambda_t\xi/(2\lambda_{t+1})\): then
\(\omega_t=0\), \(\omega_{t+1}=-\alpha\lambda_t\xi\), and
\[
 \mathcal Q(x)=(1-q)\,q^{t-1}\lambda_t\,\xi^2
 \Bigl(\frac{c_1\theta_{t+1}^2\lambda_t}{4\lambda_{t+1}}-1\Bigr).
\]
For constant \(\lambda\) and \(\theta\in(0,1]\) the certificate reads
\(c_1\le2-\theta^2\), which holds because \(c_1\le1\).

(a) and (b) are substitutions; in (a) the price coefficient is constant,
so (d) applies and the statement agrees with
Proposition~\ref{jbs:prop:eq}.
\end{proof}

\paragraph{Correction of earlier editions.}
In Editions v36.0 and v37.0 Proposition~\ref{jbs:prop:path} asserted
that every bounded solution of \eqref{jbs:eq:path} with
\(\upsilon_t>0\) and the capacity condition is an equilibrium, on the
ground that the concavity argument of Lemma~\ref{jbs:lem:br}(iii) does
not use stationarity. That assertion was false and is withdrawn. The
condition \(\upsilon_t>0\) gives optimality of the orders at the given
capacity and nothing more. If the price coefficient falls sharply from
one batch to the next, an insider can push the price at a high
\(\lambda_t\), unwind at a low \(\lambda_{t+1}\), and scale the round
trip without bound by renting capacity: with \(\theta=1\) and
\(\alpha=q=0.99\), so that \(c_1=0.970\), the coefficients
\(\lambda_1=1\), \(\lambda_t=0.1\) for \(t\ge2\) violate the necessary
condition of (d), since \(0.970>0.4\), and the largest eigenvalue of
\(\mathcal Q\) truncated to 200 periods, in the weighted norm, is
\(+1.15\). No computed path of this monograph is affected: the lot-corner
paths of Numerical result~\ref{jbs:num:lot} and Table~\ref{jbs:tab:lot}
and the unseasoned path of Numerical result~\ref{jbs:num:full} satisfy
\eqref{jbs:eq:cert}, as reported with each of them, and stationary
equilibria satisfy it by (d). What changes is the logical status of a
solved transition path: it is an equilibrium once \(\mathcal Q\le0\) has
been checked on it, and not before.

So the seasoned equilibrium of Proposition~\ref{jbs:prop:eq} and the lot
of Law~III are the fixed point and the transient of one system, with one
payoff, one capacity technology and one deadline. The system has no
closed form outside the fixed point. We solve it numerically: Newton's
method on the block-tridiagonal equations in \((g_t,A_t)\),
\(t\le K\), with \(q^K<10^{-15}\) and the closure \(A_{K+1}=A_K\), and
an outer root in \(\tau\) for the capacity condition. This is a
computation, not an existence theorem; existence for a given report
quality, for a moving fundamental, is proved in
Theorem~\ref{ji:thm:exist}. On each computed path the certificate
\eqref{jbs:eq:cert} is evaluated, as Proposition~\ref{jbs:prop:path}(n)
requires.

\begin{numresult}[the lot corner]\label{jbs:num:lot}
Let \(\Sigma=a=0\), \(s=0\), \(\Sigma_0=\sigma=\nu=1\), \(N=1\) and
\(k=10^{-8}\). At \(\Delta=0.08,0.04,0.02,0.01,0.005\) the solved path
has survival-weighted error \(V=0.36708\), \(0.35245\), \(0.34365\),
\(0.33875\), \(0.33614\) and revenue per lot \(m/\nu=0.65907\),
\(0.68123\), \(0.69361\), \(0.70020\), \(0.70361\), with first-order
residuals below \(4\cdot10^{-13}\). Polynomial extrapolation to
\(\Delta=0\) gives \(V=0.33343\) and \(m/\nu=0.707106\), against
\(\Sigma_0/3\) and \(G_{\max}=\sigma\sqrt{\Sigma_0/(2\nu)}=0.707107\) of
Theorem~\ref{fl:thm:E}(E2). At \(\Delta=0.08,0.04,0.02,0.01\) the largest
value of \(c_1\lambda_t/\lambda_{t+1}-(2-\theta_t^2)\) along the path is
\(-0.0176\), \(-0.0052\), \(-0.0014\), \(-0.0004\), so the certificate
\eqref{jbs:eq:cert} holds, with a margin that shrinks with \(\Delta\)
because \(c_1\to1\) and \(\theta_t=1\) for one insider; Section~\ref{igr:sec}
proves \(\mathcal Q<0\) for every lot-corner solution, including
\(\Delta=0.005\) (Theorem~\ref{igr:thm:lot}; at \(\Delta=0.005\) the
margin of \eqref{jbs:eq:cert} is \(-0.00010\), Numerical
result~\ref{igr:num:rt}(a)).
\end{numresult}

With a capacity rent and several insiders the same solver gives the
first solved equilibria of the deadline game with a capacity rent, which
Section~\ref{mod:fl} leaves unsolved. Table~\ref{jbs:tab:lot}
compares them with the solvency envelope of
Theorem~\ref{fl:thm:E}(E4).

\begin{table}[!htbp]
\centering
\caption{Lot equilibria with a capacity rent (\(\Sigma=a=0\),
\(\Sigma_0=\sigma=\nu=1\), \(\Delta=0.04\)). The envelope is
\(\frac{e^{\nu\Delta}-1}{\Delta}\bar{\mathcal G}(V)(1-\sqrt{2k/V})\) at
the equilibrium \(V\); the last column is \(m\) divided by
\(\frac{e^{\nu\Delta}-1}{\Delta}\bar{\mathcal G}(V)\).}\label{jbs:tab:lot}
\begin{tabular}{ccccccc}
\toprule
\(k\) & \(N\) & \(V\) & net rent & envelope & rent\(/\)envelope & revenue\(/\)cap\\
\midrule
0.002 & 1 & 0.3892 & 0.6022 & 0.6440 & 0.935 & 0.945 \\
0.002 & 2 & 0.0741 & 0.3218 & 0.5538 & 0.581 & 0.641 \\
0.002 & 3 & 0.0401 & 0.1940 & 0.4935 & 0.393 & 0.492 \\
0.010 & 1 & 0.4363 & 0.5149 & 0.5548 & 0.928 & 0.944 \\
0.010 & 2 & 0.1322 & 0.3130 & 0.4408 & 0.710 & 0.786 \\
0.010 & 3 & 0.0811 & 0.1923 & 0.3633 & 0.529 & 0.665 \\
0.050 & 1 & 0.5456 & 0.3486 & 0.3780 & 0.922 & 0.941 \\
0.050 & 2 & 0.2904 & 0.2514 & 0.2981 & 0.843 & 0.914 \\
0.050 & 3 & 0.2154 & 0.1698 & 0.2299 & 0.739 & 0.872 \\
\bottomrule
\end{tabular}
\end{table}

A monopolist with a capacity rent stays within eight per cent of the
envelope, and its error rises with the rent, from \(0.352\) at
\(k=10^{-8}\) to \(0.389\), \(0.436\) and \(0.546\), as the shift of the
peak in Theorem~\ref{fl:thm:E}(E4) indicates it should. Two or three
insiders trade the error far below \(\Sigma_0/3\), and the envelope,
which is flat below \(\Sigma_0/3\), is then far from tight for the rent.
All nine paths of Table~\ref{jbs:tab:lot} satisfy the certificate
\eqref{jbs:eq:cert}, with largest margins between \(-0.040\) and
\(-0.007\), so they are equilibria by
Proposition~\ref{jbs:prop:path}(n).

\paragraph{All four costs in one equilibrium.}
Take the benchmark of Section~\ref{jbs:sec:benchmark} and let the public
prior be uninformed, \(P_0=V_0=2\), with the report at its stationary
error from the first batch. This economy has a moving fundamental, a
research bill, a capacity rent, a fixed charge with free entry, batches
and a deadline, and its prior error exceeds its long-run error, so
none of the corner results applies. The club's report is found by
maximizing \(N\) times the solved path value minus \(\chi\rho_\Delta(s)\).

\begin{numresult}[an unseasoned market with all costs]\label{jbs:num:full}
The entry values are \(u_N=0.3201\), \(0.1137\), \(0.0513\), \(0.0281\),
\(0.0173\), \(0.0116\), \(0.0082\) for \(N=1,\dots,7\), so \(N^*=6\) at
\(f=0.01\), against \(N^*=4\) in the seasoned market. At \(N^*=6\):
\(s^*=0.75545\), \(V^*=1.07838\) (survival-weighted), total capacity
\(T=3.4516\), revenue \(m=0.77955\) against the cap \(c=0.83049\) of
Theorem~\ref{fl:thm:A}; the gap falls monotonically from \(g_0=1.2445\)
to \(0.8471\) after the first batch and to \(0.2448\) in the long run.
Path residuals are below \(10^{-13}\), \(A_t>0\) and \(\upsilon_t>0\)
throughout, the certificate \eqref{jbs:eq:cert} holds with margin
\(-0.330\) (Numerical result~\ref{ji:num:cert}), and the club's
first-order condition holds to \(10^{-8}\).
The budget identity \eqref{fl:eq:identity} holds to \(10^{-16}\) with
\[
 \Xi-(Nf+\chi R)=0.02222
 =\underbrace{0.00954}_{\Pi}+\underbrace{0.00325}_{\Xi-m(1-r)}
 +\underbrace{0.00006}_{\text{capacity mismatch}}
 +\underbrace{0.00936}_{\text{execution dispersion}} .
\]
The floor implied by Theorem~\ref{fl:thm:A} with \(P_0=V_0\) and a
stationary research error is \(0.7127\) at \(F=N^*f\) and \(0.7214\) at
the binding charge, so \(V^*\) is \(1.513\) and \(1.495\) times the
floor. In the seasoned benchmark the corresponding ratios are \(1.491\)
and \(1.433\).
\end{numresult}

In the unseasoned market three slack terms that vanish in the seasoned
equilibrium are positive. Revenue is below the cap because the cap uses
only the averaged innovation rate (the second remark after
Theorem~\ref{fl:thm:E}); a constant capacity cannot match orders that
shrink as the lot ages; and for the same reason execution cost is not
spread evenly over the life of the lot. Together they account for
\(0.0127\) of the rent cap \(0.1019\), about one eighth.

\paragraph{Verdict on the embedding.}
The answer has a positive and a negative part.

\emph{What embeds.} (1) Primitives: one economy with parameters
\((a,\Sigma,\sigma,\Delta,\nu,P_0;\chi,k,f)\) contains the seasoned
market (\(P_0=V\)) and the lot (\(\Sigma=a=0\), \(P_0=\Sigma_0\)).
(2) Bounds: the budget identity of Theorem~\ref{fl:thm:A} holds at
every point of this parameter space, and the solved equilibria satisfy
it to rounding error. (3) Equilibrium: one recursion
\eqref{jbs:eq:path} is solved by the seasoned equilibrium as its fixed
point and by the Law~III lot as its transient, and its solutions are
equilibria against all deviations exactly when they admit no profitable
round trip (Proposition~\ref{jbs:prop:path}(n)). (4) The deadline has one role in both
regimes: it discounts the insiders' continuation value. In the seasoned
market this makes them less patient and lowers the error
(Corollary~\ref{jbs:cor:limit}); in the lot it truncates the time
available to trade the prior down.

\emph{What does not.} (5) Research does not embed in the lot corner:
for \(\Sigma=0\), \(\rho_\Delta(s)=0\) for every \(s>0\), so a constant
value has no stationary research flow and Law~I is degenerate there. All
four costs are simultaneously active only when \(\Sigma>0\) and
\(P_0>V\), as in Numerical result~\ref{jbs:num:full}. For a given
report quality such an equilibrium is proved to exist for rents in an
interval (Corollary~\ref{ji:cor:all}), and for two or more insiders at every
rent with \(\bar\gamma^0>2k\) (Corollary~\ref{mru:cor:exist}); with the club's choice of report
and free entry it is available only numerically. (6) The bound of Theorem~\ref{fl:thm:A} is not attained by
the unseasoned equilibrium even on the budget surface, and the exact
envelope \eqref{fl:eq:env} is available only for \(\Sigma=0\). An
envelope that is exact for a moving fundamental with a prior above the
long-run error remains open. (7) Law~III is of a different logical kind
from the other three. Laws~I, II and~IV are solvency floors: they hold
for every solvent profile. The error \(\Sigma_0/3\) of Law~III is the
outcome of one insider's optimal patience and is undercut by two
insiders (Table~\ref{jbs:tab:lot}). What Law~III contributes to a
solvency statement is the revenue envelope \(\bar{\mathcal G}\), and
that is what Theorem~\ref{fl:thm:E} uses.

The four laws can therefore be stated for one model, the batch economy
with prior \(P_0\), and one equilibrium system covers them. They are not
four faces of one closed-form floor.

\subsection{Scope}\label{jbs:sec:scope}

\begin{enumerate}
\item Lemma~\ref{jbs:lem:br}, Propositions~\ref{jbs:prop:eq},
\ref{jbs:prop:surface} and~\ref{jbs:prop:path} and
Corollary~\ref{jbs:cor:limit} are proved. Uniqueness of the root of
\(D_N\) is proved in Section~\ref{jmc:sec} (Theorem~\ref{jmc:thm:mono});
the club's maximizer, the entry outcome, all floors
\(\underline V\) and every number in the tables are computed. The floors
are found as the first crossing of \(\Phi_\Delta\) on a grid of 600
values of \(V\) followed by a root search; a feasible interval shorter
than the grid step below the reported floor would be missed.
\item Equilibria are symmetric, linear and Markov in the pre-trade gap,
with a price rule that is Bayesian on the equilibrium path. Deviations
are unrestricted, but other equilibria are not excluded.
\item The trading stage requires \(a>0\) only for a finite \(V_0\). For
\(a=0\) and \(\nu>0\) the gap equation remains well posed, but the
club's choice of report is not, for the reason given after
Theorem~\ref{jt:thm:joint}: with a Brownian fundamental the operating
profit does not depend on \(s\).
\item The research club is one institution. The tightness ratios of
Numerical result~\ref{jbs:num:grid} are properties of this institution
on this grid, with \(a\), \(\Sigma\), \(\Delta\), \(\nu\) and \(f\) fixed.
\item In the unseasoned economy the report is assumed to be at its
stationary error from the first batch, and the transition path is
truncated. Existence of a solution of \eqref{jbs:eq:path} for a given
report quality is proved in Section~\ref{ji:sec}
(Theorem~\ref{ji:thm:exist}), and \(\mathcal Q<0\) is proved for every
solution in the lot corner (Theorem~\ref{igr:thm:lot}), for every
solution with a moving fundamental and two or more insiders
(Theorem~\ref{mru:thm:N2}), and for one insider in the ranges of
Corollary~\ref{mru:cor:N1}; uniqueness
is not claimed, and existence with the club's choice of report and free
entry is not proved.
\item Batch models with several informed traders go back to
\citet{kyle1985}, \citet{holdensubrahmanyam1992} and
\citet{fosterviswanathan1996}; a random deadline appears in
\citet{backbaruch2004} and \citet{caldenteystacchetti2010}; a stationary
market with a moving fundamental in \citet{chauvayanos2008}. The closest
recent paper found by a targeted search is \citet{viswanathanxing2026},
who place flexible information acquisition with an entropy cost before
trading in the model of \citet{kyle1985} and show that a normal signal
is without loss; there the research is chosen once, by one insider,
with no capacity cost, no deadline and no entry. The search found no
paper that solves the combination treated here (a common report with a
flow cost, a rented quadratic-cost capacity, a deadline and free entry
in one batch game). It was not exhaustive, and no claim of priority is
made.
\item The programs that produce the numbers of this section, with
their output (55 checks), are distributed with this edition in the
directory \texttt{verification/generators/v360\_joint\_budget}.
\end{enumerate}
\par\endgroup

% ===== module jmc: Uniqueness of the trading gap and research without a club (Section 7.12 of Chapter 7) =====
\begingroup
\providecommand{\E}{}\renewcommand{\E}{\mathbb E}
\providecommand{\jmcTabOpen}{}\renewcommand{\jmcTabOpen}{\begin{tabular}{ccc|cc|cccccc}\toprule
&&&\multicolumn{2}{c|}{club}&\multicolumn{6}{c}{open desks}\\
\(\sigma\)&\(k\)&\(\chi\)&\(N^*\)&\(V/\underline V\)&\(N^*\)&\(s\)&\(g\)&\(V\)&\(V/\underline V\)&\(V/\underline V^{\rm b}\)\\\midrule
0.5&0.02&0.005&5&2.031&4&0.8528&0.1012&0.9541&2.896&2.704\\
0.5&0.02&0.020&4&1.868&4&1.2589&0.0853&1.3442&2.632&2.612\\
0.5&0.02&0.080&3&1.596&3&1.5364&0.0803&1.6168&2.020&1.997\\
0.5&0.10&0.005&3&1.427&3&0.7830&0.3271&1.1101&1.763&1.647\\
0.5&0.10&0.020&3&1.347&2&0.9383&0.3640&1.3023&1.549&1.367\\
0.5&0.10&0.080&2&1.188&1&1.0143&0.4973&1.5116&1.265&1.030\\
0.5&0.30&0.005&2&1.106&2&0.6696&0.7973&1.4669&1.195&1.171\\
0.5&0.30&0.020&1&1.079&1&0.7506&0.8937&1.6443&1.079&1.017\\
0.5&0.30&0.080&0&&0&\multicolumn{5}{c}{no entry}\\
1.0&0.02&0.005&7&2.293&7&0.9497&0.0835&1.0332&3.886&3.880\\
1.0&0.02&0.020&6&2.168&5&1.1725&0.0829&1.2554&3.203&3.085\\
1.0&0.02&0.080&5&1.911&4&1.4905&0.0749&1.5653&2.548&2.484\\
1.0&0.10&0.005&5&1.524&5&0.8602&0.2837&1.1439&2.123&2.094\\
1.0&0.10&0.020&4&1.491&4&1.1232&0.2786&1.4018&1.978&1.944\\
1.0&0.10&0.080&3&1.353&3&1.3885&0.2703&1.6587&1.667&1.658\\
1.0&0.30&0.005&3&1.156&3&0.6758&0.7436&1.4194&1.322&1.293\\
1.0&0.30&0.020&2&1.122&2&0.8413&0.7591&1.6004&1.224&1.192\\
1.0&0.30&0.080&0&&0&\multicolumn{5}{c}{no entry}\\
2.0&0.02&0.005&11&2.599&10&0.9476&0.0786&1.0262&4.840&4.830\\
2.0&0.02&0.020&10&2.532&8&1.2409&0.0728&1.3137&4.215&4.172\\
2.0&0.02&0.080&8&2.270&6&1.5230&0.0664&1.5894&3.312&3.269\\
2.0&0.10&0.005&8&1.627&7&0.8541&0.2696&1.1237&2.421&2.386\\
2.0&0.10&0.020&7&1.656&6&1.1569&0.2583&1.4152&2.371&2.355\\
2.0&0.10&0.080&5&1.540&4&1.3423&0.2607&1.6030&1.973&1.933\\
2.0&0.30&0.005&5&1.189&4&0.6429&0.7200&1.3629&1.418&1.371\\
2.0&0.30&0.020&4&1.177&3&0.8454&0.7171&1.5625&1.367&1.330\\
2.0&0.30&0.080&2&1.091&1&0.7506&0.8937&1.6443&1.140&1.017\\
\bottomrule\end{tabular}}
\providecommand{\jmcTabMono}{}\renewcommand{\jmcTabMono}{\begin{tabular}{ccc|ccccccc}\toprule
\(\sigma\)&\(k\)&\(\chi\)&\(s\)&\(g\)&\(V\)&\(s_{\rm J}\)&\(g_{\rm J}\)&\(V/\underline V\)&\(V/\underline V^{\rm b}\)\\\midrule
0.5&0.02&0.005&0.3201&0.4358&0.7560&0.1581&0.1453&2.491&1.00013\\
0.5&0.02&0.020&0.5147&0.3972&0.9119&0.3013&0.1729&1.923&1.00012\\
0.5&0.02&0.080&0.7971&0.3395&1.1366&0.5629&0.2011&1.488&1.00007\\
0.5&0.10&0.005&0.3517&0.6903&1.0419&0.2233&0.3633&1.776&1.00000\\
0.5&0.10&0.020&0.5650&0.6309&1.1958&0.4102&0.4024&1.472&1.00000\\
0.5&0.10&0.080&0.8778&0.5394&1.4171&0.7506&0.4439&1.186&1.00000\\
0.5&0.30&0.005&0.4047&1.0286&1.4334&0.3325&0.8254&1.238&1.00000\\
0.5&0.30&0.020&0.6565&0.9315&1.5879&0.6275&0.8960&1.042&1.00000\\
0.5&0.30&0.080&\multicolumn{7}{c}{no equilibrium with entry}\\
1.0&0.02&0.005&0.2490&0.4498&0.6988&0.1179&0.1239&2.891&1.00013\\
1.0&0.02&0.020&0.4078&0.4185&0.8263&0.2160&0.1567&2.217&1.00013\\
1.0&0.02&0.080&0.6437&0.3711&1.0148&0.4093&0.1844&1.709&1.00010\\
1.0&0.10&0.005&0.2740&0.7114&0.9854&0.1659&0.3356&1.965&1.00000\\
1.0&0.10&0.020&0.4476&0.6638&1.1114&0.2993&0.3746&1.649&1.00000\\
1.0&0.10&0.080&0.7072&0.5900&1.2972&0.5465&0.4154&1.349&1.00000\\
1.0&0.30&0.005&0.3150&1.0621&1.3771&0.2413&0.7791&1.350&1.00000\\
1.0&0.30&0.020&0.5167&0.9861&1.5027&0.4395&0.8306&1.183&1.00000\\
1.0&0.30&0.080&\multicolumn{7}{c}{no equilibrium with entry}\\
2.0&0.02&0.005&0.1918&0.4610&0.6528&0.0872&0.1071&3.360&1.00013\\
2.0&0.02&0.020&0.3201&0.4358&0.7560&0.1577&0.1397&2.542&1.00013\\
2.0&0.02&0.080&0.5147&0.3972&0.9119&0.2971&0.1690&1.957&1.00012\\
2.0&0.10&0.005&0.2114&0.7283&0.9397&0.1273&0.3088&2.154&1.00000\\
2.0&0.10&0.020&0.3517&0.6903&1.0419&0.2191&0.3531&1.821&1.00000\\
2.0&0.10&0.080&0.5650&0.6309&1.1958&0.4022&0.3908&1.508&1.00000\\
2.0&0.30&0.005&0.2434&1.0884&1.3318&0.1769&0.7497&1.437&1.00000\\
2.0&0.30&0.020&0.4047&1.0286&1.4334&0.3217&0.7922&1.287&1.00000\\
2.0&0.30&0.080&0.6565&0.9315&1.5879&0.5933&0.8487&1.101&1.00000\\
\bottomrule\end{tabular}}
\providecommand{\jmcTabFine}{}\renewcommand{\jmcTabFine}{\begin{tabular}{ccc|cc|ccccc|cccc}\toprule
&&&\multicolumn{2}{c|}{club}&\multicolumn{5}{c|}{desks, most precise end}&\multicolumn{4}{c}{desks, least precise end}\\
\(\sigma\)&\(k\)&\(\chi\)&\(N^*\)&\(V/\underline V^{\rm b}\)&\(N^*\)&\(s\)&\(g\)&\(V/\underline V\)&\(V/\underline V^{\rm b}\)&\(N^*\)&\(s\)&\(V/\underline V\)&\(V/\underline V^{\rm b}\)\\\midrule
0.5&0.02&0.005&4&2.378&1&0.3514&0.3526&2.562&1.000&1&0.3514&2.562&1.000\\
0.5&0.02&0.020&3&1.985&1&0.5420&0.3256&1.986&1.000&1&0.5420&1.986&1.000\\
0.5&0.02&0.080&3&1.772&1&0.8177&0.2846&1.536&1.000&1&0.8177&1.536&1.000\\
0.5&0.10&0.005&3&1.396&2&0.3485&0.3609&1.229&1.175&2&0.3599&1.248&1.176\\
0.5&0.10&0.020&3&1.390&1&0.5922&0.5876&1.506&1.000&1&0.5922&1.506&1.000\\
0.5&0.10&0.080&2&1.188&1&0.8980&0.5086&1.204&1.000&1&0.8980&1.204&1.000\\
0.5&0.30&0.005&2&1.073&1&0.4364&0.9961&1.246&1.000&1&0.4364&1.246&1.000\\
0.5&0.30&0.020&1&1.017&1&0.6839&0.9060&1.042&1.000&1&0.6839&1.042&1.000\\
0.5&0.30&0.080&0&&0&\multicolumn{4}{c|}{no entry}&0&\multicolumn{3}{c}{no entry}\\
1.0&0.02&0.005&6&2.821&2&0.1817&0.1010&1.275&1.238&2&0.1946&1.333&1.241\\
1.0&0.02&0.020&5&2.529&1&0.4374&0.3405&2.282&1.000&1&0.4374&2.282&1.000\\
1.0&0.02&0.080&4&2.107&1&0.6680&0.3072&1.765&1.000&1&0.6680&1.765&1.000\\
1.0&0.10&0.005&5&1.614&2&0.2763&0.3642&1.328&1.155&2&0.2843&1.344&1.155\\
1.0&0.10&0.020&4&1.532&2&0.4391&0.3565&1.213&1.194&2&0.4548&1.236&1.196\\
1.0&0.10&0.080&3&1.362&1&0.7313&0.5525&1.375&1.000&1&0.7313&1.375&1.000\\
1.0&0.30&0.005&3&1.121&2&0.3754&0.8200&1.155&1.113&2&0.3776&1.157&1.113\\
1.0&0.30&0.020&2&1.077&1&0.5465&0.9567&1.189&1.000&1&0.5465&1.189&1.000\\
1.0&0.30&0.080&0&&0&\multicolumn{4}{c|}{no entry}&0&\multicolumn{3}{c}{no entry}\\
2.0&0.02&0.005&9&3.257&2&0.1435&0.1015&1.367&1.217&2&0.1523&1.416&1.219\\
2.0&0.02&0.020&8&3.071&1&0.3514&0.3526&2.606&1.000&2&0.2480&1.282&1.261\\
2.0&0.02&0.080&7&2.692&1&0.5420&0.3256&2.018&1.000&1&0.5420&2.018&1.000\\
2.0&0.10&0.005&7&1.731&2&0.2187&0.3667&1.405&1.134&3&0.2280&1.246&1.238\\
2.0&0.10&0.020&6&1.723&2&0.3485&0.3609&1.292&1.175&2&0.3599&1.312&1.176\\
2.0&0.10&0.080&5&1.608&1&0.5922&0.5876&1.542&1.000&1&0.5922&1.542&1.000\\
2.0&0.30&0.005&5&1.187&2&0.2971&0.8311&1.220&1.096&2&0.2986&1.222&1.096\\
2.0&0.30&0.020&4&1.180&2&0.4744&0.8053&1.143&1.131&2&0.4773&1.146&1.131\\
2.0&0.30&0.080&2&1.080&1&0.6839&0.9060&1.103&1.000&1&0.6839&1.103&1.000\\
\bottomrule\end{tabular}}
\providecommand{\jmcTabSum}{}\renewcommand{\jmcTabSum}{\begin{tabular}{lc|ccc|ccc}\toprule
&&\multicolumn{3}{c|}{\(V/\underline V\)}&\multicolumn{3}{c}{\(V/\underline V^{\rm b}\)}\\
institution&points&min&median&max&min&median&max\\\midrule
club, \(\Delta=0.1\)&25&1.079&1.524&2.599&1.017&1.477&2.588\\
open desks, \(\Delta=0.1\)&25&1.079&1.978&4.840&1.017&1.944&4.830\\
own desk, \(N=1\) imposed, \(\Delta=0.1\)&25&1.042&1.649&3.360&1.000&1.000&1.000\\
club, \(\Delta=0.01\)&25&1.078&1.626&3.268&1.017&1.608&3.257\\
own desks, \(\Delta=0.01\), precise end&25&1.042&1.328&2.606&1.000&1.000&1.238\\
own desks, \(\Delta=0.01\), coarse end&25&1.042&1.312&2.562&1.000&1.000&1.261\\
\bottomrule\end{tabular}}
\section{Uniqueness of the trading gap, and research without a club}\label{jmc:sec}

\subsection{Setting and notation}

The economy is the batch economy with a deadline of
Sections~\ref{mod:fl} and~\ref{mod:jbs}. A fundamental
\(\mu_t=\alpha\mu_{t-1}+\eta_t\) has \(\alpha=e^{-a\Delta}\), \(a>0\),
and \(\operatorname{Var}\eta_t=Q=\Sigma(1-\alpha^2)/(2a)\); noise orders
have variance \(S=\sigma^2\Delta\) per batch; the announcement rate is
\(\nu\ge0\), with \(q=e^{-\nu\Delta}\le1\) and \(c_1=q\alpha^2<1\) (since
\(a>0\) implies \(\alpha<1\)); capacity rent is \(k>0\); research costs
\(\chi\) per unit of precision rate; the fixed charge is \(f\); and the
unconditional variance is \(V_0=\Sigma/(2a)\). A research report of
stationary error \(s=\E(\mu_t-\hat\mu_t)^2\in(0,V_0)\) costs
\(\chi\rho_\Delta(s)\) per unit time, where
\[
 \iota(s)=Q-(1-\alpha^2)s,\qquad
 \rho_\Delta(s)=\frac{\iota(s)}{\Delta\,s\,(\alpha^2s+Q)} .
\]
With \(N\) insiders holding the report, \(w_t=\hat\mu_t-\alpha p_{t-1}\)
is the pre-trade gap, orders are \((b/N)w_t\) each, the price is
\(p_t=\alpha p_{t-1}+\lambda\zeta_t\), and \(g=\E(\hat\mu_t-p_t)^2\). Put
\(\gamma=\alpha^2g+\iota(s)\), \(\phi=g/\gamma\), \(y=1-\phi=\lambda b\),
\(v=\sqrt{k/(2\gamma)}\) and \(\theta=1-y(N-1)/N\). By
Proposition~\ref{jbs:prop:eq}, the stationary symmetric linear equilibria
with \(b>0\) are the roots \(g\in(g_\circ,V_0-s)\) of
\begin{equation}\label{jmc:eq:D}
 D_N(g;s)=\phi-\frac yN-2v-\frac{2c_1\,\phi\,y\,(\phi-v)}{N(1-c_1\phi^2)},
\end{equation}
where \(g_\circ\) solves \(g^2=2k\gamma\), that is \(\phi=2v\); such
roots exist when \(V_0-s>2k\), and there are none when \(V_0-s\le 2k\).
The insider's best response to the price rule, over all adapted orders,
has the value coefficient \(A\), the root of
\(A(1-c_1\phi^2)=z(\phi-v)\) with \(z=b/N\), and the capacity \(T\) with
\(\tau=1/(2T\Delta)=v/z\). The aggregate operating profit is
\(R_N(s)=(bg/\Delta)(1-\sqrt{2k\gamma}/g)\). In the research club of
Section~\ref{mod:jbs} the \(N\) entrants buy one report together and
choose \(s\) to maximize \(R_N(s)-\chi\rho_\Delta(s)\); entry continues
while the value per member is at least \(f\).

The floor of the same economy is
\(\underline V(F)=\inf\{V:\Phi_\Delta(V)\ge F\}\), with
\(\Phi_\Delta(V)=\sup_s[\Xi(V-s,H(V))-\chi\rho_\Delta(s)]\),
\(H(V)=(Q-(1-\alpha^2)V)/\Delta\) and
\[
 \Xi(G,H)=\max_{0\le M\le\sigma\sqrt{HG/(G+\Delta H)}}
 M\Bigl(1-\sqrt{\frac{2k}{G-\Delta M^2/\sigma^2}}\Bigr).
\]
Every solvent profile with a stationary report and aggregate fixed charge
\(F\) has error \(V\ge\underline V(F)\). The maximizer at
\(V=\underline V(F)\) is written \(s_{\rm J}\), and
\(g_{\rm J}=V-s_{\rm J}\).

\subsection{The gap equation has exactly one root}

\begin{theorem}[monotonicity and uniqueness]\label{jmc:thm:mono}
Let \(a>0\), \(\nu\ge0\), \(k>0\), \(N\ge1\), and \(s>0\) with
\(V_0-s>2k\). On the profitable interval \((g_\circ,V_0-s)\),
\[
 \frac{\partial D_N}{\partial g}(g;s)\ge\Bigl(1-\frac1{2N}\Bigr)\frac{\iota(s)}{\gamma^2}>0 .
\]
Hence \(D_N(\cdot;s)\) has exactly one root there: for every report
quality and every \(N\) there is exactly one stationary symmetric linear
equilibrium with trade, and \(g_N(s)\) is a smooth function of the
parameters.
\end{theorem}

\begin{proof}
Take \(\phi\) as the variable. Since
\(\partial\phi/\partial g=\iota/\gamma^2>0\), it is enough that the
derivative in \(\phi\) be at least \(1-1/(2N)\). From
\(g=\iota\phi/(1-\alpha^2\phi)\) one has
\(\gamma=\iota/(1-\alpha^2\phi)\), so
\(v(\phi)=\sqrt{k(1-\alpha^2\phi)/(2\iota)}\) and
\(w:=-v'(\phi)\ge0\). Put \(h(\phi)=\phi(1-\phi)/(1-c_1\phi^2)\). Then
\(D_N=\phi-(1-\phi)/N-2v-(2c_1/N)\,h\,(\phi-v)\) and
\begin{equation}\label{jmc:eq:Dprime}
 \frac{dD_N}{d\phi}=\Bigl[1+\frac1N-\frac{2c_1}{N}\bigl\{h'(\phi)(\phi-v)+h(\phi)\bigr\}\Bigr]
 +2w\Bigl(1-\frac{c_1h}{N}\Bigr).
\end{equation}
On the profitable interval \(\phi\ge 2v\), so \(0\le\phi-v\le\phi<1\).
Since \(c_1<1\), \(h\le\phi(1-\phi)/(1-\phi^2)=\phi/(1+\phi)\le\tfrac12\),
so the last term of \eqref{jmc:eq:Dprime} is nonnegative. A direct
computation gives \(h'(\phi)=(1-2\phi+c_1\phi^2)/(1-c_1\phi^2)^2\). Where
\(h'>0\) the numerator is at most \((1-\phi)^2\) and the denominator at
least \((1-\phi^2)^2\), so \(h'\le(1+\phi)^{-2}\). Therefore
\[
 h'(\phi)(\phi-v)+h(\phi)\le\frac{\phi}{(1+\phi)^2}+\frac{\phi}{1+\phi}
 =1-\frac1{(1+\phi)^2}\le\frac34 ,
\]
and the same bound holds where \(h'\le0\), because then the left side is
at most \(h\le\tfrac12\). The bracket in \eqref{jmc:eq:Dprime} is at
least \(1+1/N-3/(2N)=1-1/(2N)\). Existence follows from
\(D_N(g_\circ)<0<D_N(V_0-s)\).
\end{proof}

\begin{corollary}\label{jmc:cor:cs}
The root \(g_N(s)\) decreases strictly in \(N\) and in \(\nu\), and
increases strictly in \(k\), at every batch length.
\end{corollary}
\begin{proof}
On the interval, \(D_N\) is increasing in \(N\) (the two terms divided by
\(N\) are subtracted and positive), decreasing in \(c_1\) (the derivative
of \(c_1h\) in \(c_1\) is \(\phi(1-\phi)/(1-c_1\phi^2)^2>0\)) and
decreasing in \(v\) (its derivative in \(v\) is \(-2+2c_1h/N\le-1\)). The
implicit function theorem and Theorem~\ref{jmc:thm:mono} give the signs.
\end{proof}

Theorem~\ref{jmc:thm:mono} proves what Numerical
result~\ref{jbs:num:unique} checked on 400 random economies. It concerns
the trading stage; the club's choice of \(s\) and the entry outcome
remain computed.

\subsection{The benchmark report error}

Take the benchmark \(a=\tfrac14\), \(\Sigma=\sigma=1\), \(\Delta=0.1\),
\(\nu=0.5\), \(\chi=0.02\), \(k=0.1\), \(f=0.01\) with \(N=4\) of
Numerical result~\ref{jbs:num:benchmark}. Two computations of the club's
optimum differed: \(0.7531089059\) and \(0.7531088904\).

\begin{numresult}\label{jmc:num:s}
In arithmetic of at least 60 digits,
\[
 s^*=0.753108905878465567324224512853372100\ldots,\qquad
 g=0.3040134182348\ldots,
\]
\(\mathcal W_4''(s^*)=-0.2840137\). The value in Numerical
result~\ref{jbs:num:benchmark} is correct. The second value is off by
\(-1.55\cdot10^{-8}\): there \(\mathcal W_4'=4.396\cdot10^{-9}\), against
\(-6.1\cdot10^{-12}\) at the rounded first value, and the objective is
lower by only \(3.4\cdot10^{-17}\). A derivative-free golden section
search returns the same \(s^*\) to 30 digits. An interval computation,
which encloses \(g\) by the sign change of the increasing function
\eqref{jmc:eq:D}, shows that \(\mathcal W_4'\) is positive at
\(s^*-10^{-20}\) and negative at \(s^*+10^{-20}\).
\end{numresult}

The cause of the second value is the optimizer. A bounded Brent search in
double precision stops at a step of order
\(\sqrt{\varepsilon_{\rm mach}}\,|s|\approx10^{-8}\) whatever tolerance
is requested, and a difference of objective values of \(10^{-17}\) is at
the level of rounding.

\subsection{Research without a club}

The club picks the report that maximizes the insiders' joint profit. Is
the finding of Section~\ref{mod:jbs} that the excess of \(V^*\) over the
floor comes from too little research a property of that institution? We
keep one common source, so that information sets are nested and
equilibrium can be solved, and change who pays and who sees.

\subsubsection*{Competing vendors reproduce the club}

\begin{proposition}\label{jmc:prop:vendor}
Assume that \(R_N-\chi\rho_\Delta\) attains its maximum on \((0,V_0)\).
Let vendors with the cost \(\chi\rho_\Delta(s)\) of a report post offers
(quality \(s\), total fee \(P\)) to the \(N\) entrants, who coordinate on
accepting a single offer that maximizes \(R_N(s)-P\). If entry of vendors
is free, every accepted equilibrium offer has \(P=\chi\rho_\Delta(s)\)
and \(s\) maximizes \(R_N-\chi\rho_\Delta\).
\end{proposition}
\begin{proof}
An accepted offer has \(P\ge\chi\rho_\Delta(s)\), or the vendor
withdraws. If
\(R_N(s)-P<\max_{s'}[R_N(s')-\chi\rho_\Delta(s')]\), an entrant vendor
offers a maximizer at a fee slightly above its cost, is accepted and
earns a positive profit.
\end{proof}

\subsubsection*{Open desks: each insider pays for what all insiders see}

Each insider buys a precision rate \(\delta_i\) at \(\chi\delta_i\), and
all insiders observe the pooled report, of rate \(\rho=\sum\delta_i\).
The quality is known when trading starts, as for the club report. Write
\(R_N(\rho)\) for the profit at rate \(\rho\).

\begin{proposition}\label{jmc:prop:open}
Every maximizer of \(R_N(\rho)-N\chi\rho\), split in any way into shares
\(\delta_i\ge0\), is an equilibrium of the contribution game. For
\(N\ge2\) its rate is at most the club's rate, and strictly less when the
club optimum is interior and differentiable.
\end{proposition}
\begin{proof}
Insider \(i\) obtains \(R_N(\rho)/N-\chi(\rho-\rho_{-i})\), and a
maximizer of \(R_N/N-\chi\rho\) over all \(\rho\ge0\) is a maximizer over
\(\rho\ge\rho_{-i}\). Let \(\rho_{\rm o}\) and \(\rho_{\rm c}\) be the
two choices. Adding
\(R_N(\rho_{\rm o})-N\chi\rho_{\rm o}\ge R_N(\rho_{\rm c})-N\chi\rho_{\rm c}\)
and
\(R_N(\rho_{\rm c})-\chi\rho_{\rm c}\ge R_N(\rho_{\rm o})-\chi\rho_{\rm o}\)
gives \((N-1)\chi(\rho_{\rm c}-\rho_{\rm o})\ge0\). Both first-order
conditions cannot hold at one interior point when \(N\ge2\) and
\(\chi>0\).
\end{proof}

Under free riding the under-provision is therefore larger than in the
club.

\subsubsection*{Own desks: each insider pays for what only that insider sees}

\begin{definition}\label{jmc:def:desk}
Each insider chooses the stationary error \(s_i\) of a private reading of
the common source and pays \(\chi\rho_\Delta(s_i)\). A reading finer than
\(s\) is the common reading plus an independent observation; a coarser
one is the common reading plus independent noise. The choice is not
observed by others or by the market maker. A \emph{symmetric desk
equilibrium} at \(s\) is the trading equilibrium at \(s\) from which no
insider gains by changing \(s_i\), capacity and orders together. Readings
have been running long enough to be stationary. Total research spending
is \(N\chi\rho_\Delta(s)\).
\end{definition}

Fix the profile at \(s\) and let \(\Gamma=(1-q)\gamma+qn\), where
\(n=\alpha^2\lambda^2S+\iota(s)\). Let \(A(\tau)\) be the best-response
coefficient at \(\tau\), \(\upsilon=\lambda+\tau-c_1\lambda^2A\),
\(z_0=\theta(1-2c_1\lambda A)/(2\upsilon)\),
\(K=1-s/(\alpha^2s+Q)\) the gain of the common reading, and
\begin{equation}\label{jmc:eq:B}
 B=\frac{z_0/2+c_1KA(\theta-\lambda z_0)}{1-c_1(1-K)(\theta-\lambda z_0)},\qquad
 M=\tfrac12-c_1\lambda\bigl(KA+(1-K)B\bigr).
\end{equation}

\begin{lemma}[a finer reading]\label{jmc:lem:fine}
For \(s_i<s\) and capacity \(T\), the best payoff is
\[
 \frac1\Delta\Bigl[A\,\Gamma+(s-s_i)\frac{M^2}{\upsilon}\Bigr]-kT ,\qquad
 \tau=\frac1{2T\Delta},
\]
exactly, not only to first order.
\end{lemma}
\begin{proof}
The insider knows \(w_t\) and also \(e_t=\hat\mu^i_t-\hat\mu_t\), where
\(\operatorname{Var}e_t=s-s_i=:d\) and \(e_t\) is independent of the
common history, hence of \(w_t\). The expected gain of an order \(x\) is
\(x(e_t+\theta w_t-\lambda x)-\tau x^2\), and
\[
 w_{t+1}=\alpha(\theta w_t-\lambda x_t-\lambda u_t)+K(\alpha e_t+r_{t+1}),\qquad
 e_{t+1}=\alpha(1-K)e_t+\xi^i_{t+1}-Kr_{t+1},
\]
where \(r_{t+1}\) is the own error in forecasting the next common
observation and \(\xi^i_{t+1}\) is the innovation of \(\hat\mu^i\). Let
\(P(w,e)=Aw^2+2Bwe+Ce^2\), where
\(C=[c_1(K^2A+2K(1-K)B)+M^2/\upsilon]/(1-c_1(1-K)^2)\). For all real
\((w,e,x)\),
\[
 x(e+\theta w)-(\lambda+\tau)x^2
 +q\,P\bigl(\alpha(\theta w-\lambda x+Ke),\alpha(1-K)e\bigr)
 =P(w,e)-\upsilon\Bigl(x-z_0w-\frac M\upsilon e\Bigr)^2 .
\]
The \(w^2\) coefficient is the equation of \(A\), the \(we\) coefficient
is \eqref{jmc:eq:B}, the \(e^2\) coefficient defines \(C\). Summing with
weights \(q^{t-1}\) as in the single-state case shows that no admissible
order sequence exceeds
\((1-q)\E P(w_1,e_1)+q\,\E P(\eta_w,\eta_e)\), and that
\(x=z_0w+(M/\upsilon)e\) attains it. The noise \((\eta_w,\eta_e)\) has
\(\operatorname{Var}\eta_w=n-\alpha^2K^2d\),
\(\operatorname{Cov}(\eta_w,\eta_e)=-\alpha^2K(1-K)d\),
\(\operatorname{Var}\eta_e=d\,(1-\alpha^2(1-K)^2)\). Inserting these, the
value is
\(A\Gamma+d\,[C(1-c_1(1-K)^2)-c_1K^2A-2c_1K(1-K)B]=A\Gamma+d\,M^2/\upsilon\).
\end{proof}

\begin{lemma}[a coarser reading]\label{jmc:lem:coarse}
For \(s_i>s\) the best payoff is
\(A[\Gamma-(1-c_1\theta^2)\bar P]/\Delta-kT\), where \(\bar P\) is the
survival-weighted error variance of the insider's estimate of \(w_t\).
With \(d=s_i-s\), \(b_-=b(N-1)/N\), \(a_i=\alpha(1-K_i)\) and \(K_i\) the
gain of the own reading, \(\bar P\) is constant in time and
\(d-b_-^2d^2/(S(1-a_i^2))\le\bar P\le d\).
\end{lemma}
\begin{proof}
The insider observes the own reading and past order flow. The estimate
\(\hat w\) obeys \(\hat w_{t+1}=\alpha(\theta\hat w_t-\lambda x_t)\) plus
an innovation, so the completion of the square for one state applies with
the same \(A\), with \(\E\hat w_1^2=\gamma-\bar P\) and innovation
variance \(n-(1-\alpha^2\theta^2)\bar P\) in the stationary filter. This
gives the value. Without order flow the error of \(\hat\mu_t\) is
\(d_t=a_id_{t-1}+(K-K_i)r_t-K_i\nu_t\) with variance \(d\), where
\(\nu_t\) is the added noise; more information cannot raise it. Past
flows add the observations \(b_-d_l+u_l\), \(l<t\), up to known terms,
and \(\operatorname{Cov}(d_t,d_l)=a_i^{t-l}d\). The variance reduction
from these observations is at most
\((b_-^2/S)\sum_{l<t}\operatorname{Cov}(d_t,d_l)^2
\le b_-^2d^2/(S(1-a_i^2))\).
\end{proof}

\begin{theorem}[marginal values]\label{jmc:thm:G}
At the equilibrium capacity, the payoff before research costs has, per
unit of error variance,
\[
 G_+=\frac{M^2}{\upsilon\Delta}\ \text{(gain from a finer reading)},\qquad
 L=\frac{(1-c_1\theta^2)A}{\Delta}\ \text{(loss from a coarser one)} .
\]
A symmetric desk equilibrium at \(s\) requires
\(G_+\le\chi|\rho_\Delta'(s)|\le L\). For \(N=1\),
\(G_+=L=(1-c_1)A/\Delta\).
\end{theorem}
\begin{proof}
The payoff is the maximum over \(T\) of the expressions of
Lemmas~\ref{jmc:lem:fine} and~\ref{jmc:lem:coarse}, with a unique
maximizer at \(d=0\), so its one-sided derivatives are the partial
derivatives there. The two conditions say that neither refining nor
coarsening pays. For \(N=1\), \(\theta=1\), and \(B=A\) solves
\eqref{jmc:eq:B}: then \(M=\upsilon z_0\) and the equation of \(A\) reads
\(\upsilon z_0^2=(1-c_1)A\).
\end{proof}

\subsubsection*{Frequent batches}

Let \(\Delta\downarrow0\) with the other parameters and \(s\) fixed,
\(\Sigma-2as>4ak\). Let \(g\) solve the limit gap equation
\(N(1-r)(\beta+2\hat q)=\hat q(2-r)\), where \(r=\sqrt{2k/g}<1\),
\(\beta=\nu+2a\), \(\hat q=(\Sigma-2as-2ag)/g\), and put
\(\kappa_s=(\Sigma-2as)/s\), \(H=\hat qg\). The floor's cap tends to
\(\sigma\sqrt H(1-\sqrt{2k/G})\), so its marginal value of the gap is
\(\Xi_G=\sigma\sqrt H\,r/(2g)\) at \(G=g\).

\begin{theorem}[a desk captures the \(N\)th part]\label{jmc:thm:limit}
\[
 L\to\frac{\Xi_G}{N},\qquad\frac{G_+}{L}\to\Bigl(\frac{2M_0}{r}\Bigr)^2,\qquad
 2M_0=\frac{\beta+\hat q(1-1/N)+\kappa_sr}{\beta+\kappa_s+\hat q}.
\]
The ratio equals \(1\) for \(N=1\) and is strictly below \(1\) for
\(N\ge2\).
\end{theorem}
\begin{proof}
One has \(y/\Delta\to\hat q\), \(v\to r/2\),
\(b/\Delta\to\sigma\sqrt{\hat q/g}\),
\((1-c_1\phi^2)/\Delta\to\beta+2\hat q\),
\((1-c_1\theta^2)/\Delta\to\beta+2\hat q(1-1/N)\) and
\(K/\Delta\to\kappa_s\). Hence
\[
 A\to\frac{\sigma\sqrt{\hat q/g}\,(1-r/2)}{N(\beta+2\hat q)},\qquad
 L\to\frac{\sigma\sqrt{\hat q/g}\,(1-r/2)\,(\beta+2\hat q(1-1/N))}{N(\beta+2\hat q)} .
\]
The gap equation gives \(\beta+2\hat q=\hat q(2-r)/(N(1-r))\), so
\(\beta+2\hat q(1-1/N)=\hat q r/(N(1-r))\), and
\(L\to\sigma\sqrt{\hat q/g}\,r/(2N)=\Xi_G/N\). Next
\(\lambda A\to(1-r)/2\), and \eqref{jmc:eq:B} gives
\(\lambda B\to[\hat q/(2N)+\kappa_s(1-r)/2]/(\beta+\kappa_s+\hat q)\), so
\(M\to M_0\). Since \(\upsilon\Delta\to rN/(2\sigma\sqrt{\hat q/g})\),
\(G_+\to(2\sigma\sqrt{\hat q/g}/(rN))M_0^2\), which gives the ratio.
Finally \(2M_0<r\) is equivalent to \((1-r)\beta<\hat q(r-1+1/N)\), and
\((1-r)\beta=\hat q[(2-r)/N-2(1-r)]\) turns this into
\((1-r)/N<1-r\). For \(N=1\) it is an equality.
\end{proof}

\begin{corollary}[where research is short]\label{jmc:cor:short}
Let \(V=s+g\) be a limit desk equilibrium and \(s_{\rm J}(V)\) the
research error that maximizes \(\Xi(V-s',H)-\chi\rho(s')\), with
\(\rho(s')=(\Sigma-2as')/s'^2\). If \(N\ge2\) then \(s>s_{\rm J}(V)\): at
its own pricing error the market buys strictly too little research, and
shifting error from the gap to research would raise the charge it can
carry. If \(N=1\) then \(s=s_{\rm J}(V)\) and \(\Phi(V)\) equals the
equilibrium rent net of research: the unobserved monopolist sits on the
frontier, for every \(\nu\).
\end{corollary}
\begin{proof}
\(h(s')=\Xi_G(V-s')-\chi|\rho'(s')|\) is strictly increasing, since
\(\Xi\) is concave in \(G\) and \(|\rho'(s')|=2(\Sigma-as')/s'^3\)
decreases. Its zero is \(s_{\rm J}(V)\). At a desk equilibrium
\(\chi|\rho'(s)|\le L=\Xi_G/N\), so \(h(s)\ge(1-1/N)\Xi_G\), with
equality \(h(s)=0\) when \(N=1\).
\end{proof}

At \(N=1\), \(V\) equals the floor \(\underline V\) at the charge equal
to that rent whenever \(\Phi\) is increasing up to \(V\). The club with
one member does not have this property when \(\nu>0\), because it takes
into account how the report moves the price rule.

For \(N\ge2\), \(G_+<L\) means that the first-order conditions hold on a
whole interval of \(s\): refining is worth less than what coarsening
loses. At coarse batches the order can reverse.

\begin{numresult}[existence]\label{jmc:num:exist}
At \(\Delta=0.1\), for \(k\in\{0.02,0.1,0.3\}\), \(\nu=\tfrac12\), a scan
over \(N=2,\ldots,20\) and 160 values of \(s\) finds no point with
\(G_+\le\chi|\rho_\Delta'|\le L\) at any of the 27 parameter points: we
find no symmetric desk equilibrium with two or more insiders. At
\(\Delta=0.01\) such intervals exist. At both ends of the selected
interval, at all 25 points with entry, no profitable deviation was found
among 40 finer readings, 14 coarser ones and no reading at all, each with
its best capacity (finer by Lemma~\ref{jmc:lem:fine}, coarser by a Kalman
filter). This is a check on a grid, not a proof of global optimality.
\end{numresult}

\subsection{Tightness under the four institutions}

Tables~\ref{jmc:tab:sum}--\ref{jmc:tab:fine} use \(a=\tfrac14\),
\(\Sigma=1\), \(\nu=\tfrac12\), \(f=0.01\). \(\underline V\) is the floor
at the charge \(N^*f\), and \(\underline V^{\rm b}\) the floor at the
binding charge \(N^*u_{N^*}\), where \(u\) is the value per insider after
that insider's research bill.

\begin{table}[!htbp]\centering\small
\jmcTabSum
\caption{Summary over the points with entry. The first row reproduces the
club values of Numerical result~\ref{jbs:num:grid}.}\label{jmc:tab:sum}
\end{table}

\begin{table}[!htbp]\centering\scriptsize
\jmcTabOpen
\caption{Open desks against the club, \(\Delta=0.1\).}\label{jmc:tab:open}
\end{table}

\begin{table}[!htbp]\centering\scriptsize
\jmcTabMono
\caption{One insider with an own, unobserved desk, \(\Delta=0.1\). The
number of insiders is imposed: free entry is not defined here, since no
symmetric equilibrium with two was found.}\label{jmc:tab:mono}
\end{table}

\begin{table}[!htbp]\centering\scriptsize
\setlength{\tabcolsep}{2.5pt}
\jmcTabFine
\caption{Own desks with free entry at \(\Delta=0.01\). The two ends of
the interval of symmetric equilibria are \(\chi|\rho_\Delta'|=L\) (most
precise) and \(\chi|\rho_\Delta'|=G_+\) (least precise).}\label{jmc:tab:fine}
\end{table}

\begin{numresult}[what survives]\label{jmc:num:verdict}
\emph{Club and competing vendors.} \(s>s_{\rm J}\) and \(g<g_{\rm J}\) at
all 25 points: the whole excess over the floor is missing research.
\emph{Open desks.} \(s>s_{\rm J}\) at all 25 points and \(g<g_{\rm J}\)
at 23. At the other two, with one insider, research is still 83 and 78
per cent of the excess. The error is above the club's at 24 points and
equal at one.
\emph{Own desks, \(\Delta=0.01\).} \(s>s_{\rm J}\) and \(g>g_{\rm J}\) at
all 25 points: research accounts for between 26 and 97 per cent of the
excess, with a median near one half, and the trading gap for the rest.
The statement that the whole excess is missing research does not survive.
With one insider \(V/\underline V^{\rm b}=1\) to within \(10^{-7}\):
measured at the rent actually earned there is no excess at all, and what
is left against \(\underline V(f)\) is the rent above the bills. With two
or three insiders \(V/\underline V^{\rm b}\) is between \(1.10\) and
\(1.26\).
\end{numresult}

\subsection{Limits of these statements}

Information is nested: all readings come from one source. Insiders with
independent private signals face an inference problem about each other
that is not solved in this section; Section~\ref{ji:sec} solves it in
continuous time in closed form on a one-parameter family of costs, and
Section~\ref{igr:sec} constructs the best-response hierarchy and solves
generic-cost equilibrium candidates numerically. Deviations in the desk game keep the precision
constant in time. Asymmetric and mixed equilibria of the desk game are
not examined, so the absence of a symmetric equilibrium at coarse batches
does not say what the market does there. Theorem~\ref{jmc:thm:limit} and
Corollary~\ref{jmc:cor:short} concern the limit of the batch equations;
no continuous-time game is solved, and existence of desk equilibria is
shown only numerically. The club optimum, the entry outcome and all
floors are computed. No claim of priority is made: interval multiplicity
from a kink in the value of information is familiar from the literature
on information choice \citep{hellwigveldkamp2009}, and private provision
of a shared good is classical. The programs that produce the tables and
the 60-digit verification (50 checks) are distributed with this edition
in the directory \nolinkurl{verification/generators/v370_joint_mono_comp}.
\par\endgroup

% ===== module ji: independent private research, and existence for the transition system (continues Sections 7.11 and 7.12, modules jbs and jmc) =====
\begingroup
\providecommand{\E}{}\renewcommand{\E}{\mathbb E}
\providecommand{\av}{}\renewcommand{\av}[1]{\langle #1\rangle}
\section[Independent private research, and a transition equilibrium with all costs]{Independent private research, and a proved transition equilibrium with all costs}\label{ji:sec}

Two restrictions of Sections~\ref{mod:jbs} and~\ref{jmc:sec} are removed
here, and the round-trip condition of Proposition~\ref{jbs:prop:path} is
verified on a proved path.

The first restriction is the single source of research. In the club
economy all insiders read one report, and in Section~\ref{jmc:sec} each
insider's private desk is a refinement of one common source, so that
research signals are nested. What happens to the budget when desks are
independent? The natural conjecture is that a symmetric linear
equilibrium lives on three states: the public posterior, the insider's
own estimate and her forecast of the average rival estimate. The
conjecture is false in general (Theorem~\ref{ji:thm:closure}). An
insider's forecast of a rival's estimate is spanned by her own estimate
at exactly one trading intensity, and it is not spanned at all when
nobody trades. At that intensity the game has an exact stationary
equilibrium against all order processes and all capacities, but only at
one capacity rent for each research precision
(Theorem~\ref{ji:thm:br}); the marginal value of precision is a single
number, with no kink (Theorem~\ref{ji:thm:G}); and on this own-forecast
closure family, when research is precise, the rent net of research is
positive for two and three insiders and negative for four or more
(Theorem~\ref{ji:thm:limit}). On this closure family the excess of the
pricing error over the joint floor is almost entirely the pricing gap,
with the research part lying between \(-0.11\) and \(0.07\) on the
computed closure grid (Section~\ref{igr:sec} shows that neither the
four-insider exclusion nor the nonpositive precise-research share extends
to generic costs outside this family, though the pricing gap remains the
larger part of the excess).

The second restriction is that the transition system
\eqref{jbs:eq:path} of the unseasoned market was solved numerically
only. Theorem~\ref{ji:thm:exist} proves that for a given report quality
it has a bounded solution with the capacity condition if and only if
the survival-weighted no-trade gap exceeds \(2k\). Not every solution is
an equilibrium: with a price coefficient that varies over time a
solution must in addition admit no profitable round trip, a condition
that Proposition~\ref{jbs:prop:path}(n)
states. Corollary~\ref{ji:cor:all} shows that for rents in an interval
below the existence threshold every solution satisfies it, which gives
a proved equilibrium in which research, capacity, entry and the deadline
all carry a cost and the prior error exceeds the long-run error. For two or
more insiders this holds at every rent below the existence threshold
(Corollary~\ref{mru:cor:exist}).

\subsection{Independent private signals}\label{ji:sec:indep}

\subsubsection*{The game}
The game is in continuous time; it is not the limit of the batch game of
Section~\ref{mod:jbs}, which is not solved with independent signals. The
fundamental is \(d\mu=-a\mu\,dt+\sqrt{\Sigma}\,dW\) with \(a,\Sigma>0\).
There are \(N\ge2\) insiders; put \(n=N-1\). Insider \(i\) observes
\(dy_i=\mu\,dt+\tau^{-1/2}dW_i\), where the \(W_i\) are independent of
each other and of \(W\); in this subsection \(\tau\) is the precision of
a private signal, and the capacity cost parameter of
Section~\ref{mod:jbs} is written \(\tau_c\). The order flow is
\(dY=\sum_ix_i\,dt+\sigma\,dB\), the price is
\(p_t=\E[\mu_t\mid Y_s,s\le t]\), and insider \(i\) observes \(y_i\) and
\(Y\). With capacity \(T\) the payoff is
\[
 \av{x_i(\mu-p)-x_i^2/(2T)}-kT,\qquad
 \av{f}=\nu\int_0^\infty e^{-\nu t}\E f_t\,dt ,\quad \nu>0 .
\]
Research costs \(\chi\tau\) per unit time. All processes are stationary
at \(t=0\). Write \(m_i=\E[\mu\mid y_i,Y]\) and \(e_i=m_i-p\).

\begin{definition}\label{ji:def:own}
An \emph{own-forecast profile} is \(x_i=\beta e_i\) with \(\beta>0\) such
that each insider's forecast of each rival's estimate is spanned by the
own estimate: \(\E[e_j\mid y_i,Y]=c\,e_i\) for \(j\ne i\).
\end{definition}

This is the reduction to the common posterior, the own estimate and the
average rival forecast error: the last is then a multiple of \(e_i\).

\subsubsection*{The reduction holds at one trading intensity only}

For \(c\in(0,\tfrac1{N+1})\) define
\[
 u(c)=\frac{2ac(1+nc)}{1-(N+1)c},\qquad
 F(c)=1+\frac{n^2c(1-c)}{(1+nc)^2}.
\]

\begin{theorem}[closure]\label{ji:thm:closure}
There is exactly one own-forecast profile whose filtering and pricing are
Bayesian. Its constant \(c\) is the unique root in \((0,\tfrac1{N+1})\) of
\begin{equation}\label{ji:eq:c}
 \tau\Sigma=2a\,u(c)+u(c)^2F(c),
\end{equation}
and, with \(\Gamma=\E(\mu-m_i)^2\) and \(\Omega=\E e_i^2\),
\[
 \Gamma=\frac{u(c)}{\tau},\quad \Omega=\frac{c\,\Gamma}{1-c},\quad
 \beta^2=\frac{\sigma^2\tau(1-c)}{c(1+nc)^2},\quad
 \lambda=\frac{N\beta\Omega}{\sigma^2},\quad
 V:=\E(\mu-p)^2=\Gamma+\Omega ,
\]
where \(dp=-ap\,dt+\lambda\,dY\).
\end{theorem}

\begin{proof}
\emph{Necessity.} Put \(u=\mu-p\), \(\varepsilon_i=\mu-m_i\),
\(\delta_j=e_j-c\,e_i\) and \(\varsigma=\E\varepsilon_ie_j\). By
assumption \(\E[\delta_j\mid y_i,Y]=0\) for all \(t\). Since \(p\) is the
public posterior and \(\E[e_j\mid Y]=0\), the price gain is
\(\lambda=\operatorname{Cov}(u,\beta\sum_je_j)/\sigma^2=N\beta\Omega/\sigma^2\).
The flow innovation of insider \(i\) is
\(\beta\sum_{j\ne i}\delta_j\,dt+\sigma\,dB\), so the gains of \(m_i\) are
\(\tau\Gamma\) on \(dy_i-m_i\,dt\) and \(g=\beta n\varsigma/\sigma^2\) on
the flow innovation. Symmetry and the assumption give
\(\operatorname{Cov}(e_j,e_l)=c\,\Omega\) for \(j\ne l\). The filter of
the identically vanishing process \(\E[\delta_j\mid y_i,Y]\) must have
zero gain on both innovations and zero drift. The gain on \(y_i\) is
\(\tau(\varsigma-c\Gamma)\), hence
\begin{equation}\label{ji:eq:A}
 \varsigma=c\,\Gamma,\qquad g=\beta nc\Gamma/\sigma^2 .
\end{equation}
The gain on the flow vanishes if and only if
\(\beta\operatorname{Cov}(\delta_j,\sum_{l\ne i}\delta_l)+(1-c)(g-\lambda)\sigma^2=0\).
Since
\(\operatorname{Cov}(\delta_j,\sum_{l\ne i}\delta_l)=(1-c)(1+nc)\Omega\)
and \(c=1\) is impossible (the signals have independent noises), this is
\begin{equation}\label{ji:eq:B}
 \lambda-g=\beta(1+nc)\Omega/\sigma^2 .
\end{equation}
The drift of \(\E[\delta_j\mid y_i,Y]\) is
\((1-c)\bigl[\tau\Gamma-(\lambda-g)\beta(1+nc)\bigr]e_i\), hence
\begin{equation}\label{ji:eq:C}
 \tau\Gamma=(\lambda-g)\beta(1+nc).
\end{equation}
Inserting \(\lambda\) and \(g\) in \eqref{ji:eq:B} gives
\(\Omega=c\Gamma/(1-c)\), so \(c\in[0,1)\). Then \eqref{ji:eq:C} gives the
formula for \(\beta^2\), and \(c>0\) because \(\Omega>0\). The two
stationary variance equations are
\[
 0=-2a\Gamma+\Sigma-\tau\Gamma^2-g^2\sigma^2,\qquad
 0=-2a(\Gamma+\Omega)+\Sigma-\lambda^2\sigma^2 .
\]
Their difference, after substitution of \(\Omega\), \(\beta\), \(g\) and
\(\lambda\), is \(\tau\Gamma\,[1-(N+1)c]=2ac(1+nc)\), so
\(c<\tfrac1{N+1}\) and \(\tau\Gamma=u(c)\). The first equation then reads
\eqref{ji:eq:c}. The function \(u\) increases from \(0\) to \(\infty\)
and \(F\) increases on the interval, because the derivative of
\(c(1-c)/(1+nc)^2\) has the sign of \(1-(N+1)c\). So the root is unique.

\emph{Sufficiency.} Let the rivals and insider \(i\) use these gains. The
filter of insider \(i\) for \((u,S)\), \(S=\sum_{j\ne i}e_j\), has error
covariance
\[
 R=\begin{pmatrix}\Gamma&nc\Gamma\\ nc\Gamma&
 n(1-c)(1+nc)\Omega\end{pmatrix},
\]
which solves the filtering Riccati equation by the identities above; its
gains are \(\tau\Gamma(1,nc)^{\top}\) on the signal and
\((g-\lambda)(1,nc)^{\top}\) on the flow, and its error dynamics are
stable: the matrix \(A_e\) of \eqref{ji:eq:Ae} below has negative trace
\(-(\kappa+d)\) and positive determinant \(\kappa d+h^2\). Hence
\(\E[S\mid y_i,Y]=nc\,e_i\) on the path, and by symmetry among the rivals
\(\E[e_j\mid y_i,Y]=c\,e_i\).
\end{proof}

\begin{corollary}\label{ji:cor:false}
The three-variable reduction is false for a general trading intensity,
and it is false without trading: if \(\beta=0\), \eqref{ji:eq:C} reads
\(\tau\Gamma=0\). A rival's estimate weights past signals with a kernel
that differs from the smoothing kernel of insider \(i\), so
\(\E[e_j\mid y_i,Y]\) needs a further statistic, and the rival's order
would then have to depend on it (compare \citealp{huotakayama2025}, who
note that finite-state ARMA representations for higher-order beliefs can
fail under endogenous information aggregation).
\end{corollary}

\begin{proof}
For a linear profile \(x_i=\beta e_i\) with Bayesian filtering, the
necessity part of the proof of Theorem~\ref{ji:thm:closure} shows that
the spanning property forces \eqref{ji:eq:C}, which with \(\beta=0\) and
\(c<1\) contradicts \(\tau,\Gamma>0\), and for \(\beta>0\) fixes
\(\beta^2\).
\end{proof}

\subsubsection*{Best response and capacity}
Let insider \(i\) deviate in orders and capacity while keeping precision
\(\tau\). Put \(S_i=\E[S\mid y_i,Y]\), \(v=e_i\), \(z=S_i-nc\,v\),
\(h=g\beta\), \(\kappa=a+\tau\Gamma+nch\) and
\(d=a+\tau\Gamma+(2+nc)h\).

\begin{proposition}\label{ji:prop:state}
For every admissible order process,
\[
\begin{aligned}
 dv&=\bigl[-(a+\lambda\beta nc)v-\lambda\beta z-\lambda x\bigr]dt
 +dM,\\
 dz&=-\bigl[d\,z+g\,(x-\beta v)\bigr]dt ,
\end{aligned}
\]
with \(M\) a Brownian motion that does not depend on the orders.
\end{proposition}
\begin{proof}
The filtering error does not depend on \(x\), which insider \(i\) knows.
The innovation loadings of \(S_i\) are \(nc\) times those of \(v\) (the
gains above are both proportional to \((1,nc)^{\top}\)), so \(z\) has no
noise. Its drift follows from \(de_j\) and \(dp\) with \eqref{ji:eq:A} to
\eqref{ji:eq:C}.
\end{proof}

Let \(X=(v,z)^{\top}\),
\(M_0=\begin{pmatrix}-(a+\lambda\beta nc)&-\lambda\beta\\ h&-d\end{pmatrix}\),
\(b=(-\lambda,-g)^{\top}\), and
\[
 P_{11}=\frac{\beta(1-\xi)}{D_1},\quad
 P_{21}=-\frac{\lambda\beta P_{11}}{D_2},\quad
 \xi=\frac{1-2R_*}{2(1-R_*)},\quad
 R_*=\frac{\lambda\beta}{D_1}\Bigl(1-\frac{h}{D_2}\Bigr),
\]
where \(D_1=\nu+2a+2\lambda\beta(1+nc)\) and
\(D_2=\nu+a+d+\lambda\beta(1+nc)\). Then \(0<R_*<\tfrac12\) and
\(0<\xi<\tfrac12\).

\begin{theorem}[equilibrium of the trading stage]\label{ji:thm:br}
The profile of Theorem~\ref{ji:thm:closure} is optimal against all order
processes and all capacities if and only if
\[
 k=2\xi^2\Omega,\qquad\text{with capacity }T=\beta/(2\xi).
\]
Hence for every \((a,\Sigma,\sigma,\nu,\tau,N)\) there is exactly one
capacity rent at which independent research has an own-forecast
equilibrium. The payoff before research costs is
\(\beta\Omega(1-2\xi)>0\).
\end{theorem}
\begin{proof}
Put \(\tau_c=\xi/\beta\) and consider the gain \(\av{xv-\tau_cx^2}\). The
Hamilton--Jacobi--Bellman equation has the quadratic solution
\(X^\top PX\) plus a constant, with
\(\nu P=M_0^\top P+PM_0+\tau_cKK^\top\),
\(K=(e_1+2Pb)/(2\tau_c)\), and feedback \(x=K^\top X\). The \(z\) row of
the closed loop has no \(v\) term if \(K_1=\beta\), and then the
\((1,1)\) and \((2,1)\) equations give the displayed \(P_{11}\) and
\(P_{21}\); \(P_{22}\) drops out of both. The condition \(K_1=\beta\)
reads \(2\xi=1-2\lambda P_{11}-2gP_{21}\), which is the displayed
\(\xi\). The \((2,2)\) equation is
\[
 \frac{g^2}{\tau_c}P_{22}^2
 +\Bigl(\frac{2\lambda gP_{21}}{\tau_c}-\nu-2d\Bigr)P_{22}
 +\frac{\lambda^2P_{21}^2}{\tau_c}-2\lambda\beta P_{21}=0 .
\]
Its discriminant equals
\(\Delta_{22}=(\nu+2d)^2-4\lambda gP_{21}(\nu+2d-2h)/\tau_c>0\) because
\(P_{21}<0\) and \(d>h\); take the smaller root. This is the stabilising
solution: since \(K_1=\beta\), the discounted closed-loop matrix
\(M_0+bK^\top-\tfrac\nu2I\) is upper triangular, its first eigenvalue is
negative for either root, and its second is
\(-\tfrac12\sqrt{\Delta_{22}}<0\) for the smaller root and
\(+\tfrac12\sqrt{\Delta_{22}}>0\) for the larger, so only the smaller
root gives a closed loop along which the discounted quadratic value is
finite and the transversality term vanishes. \(M_0\) has negative trace
and positive determinant, so \(P\), which solves
\((M_0-\tfrac\nu2)^\top P+P(M_0-\tfrac\nu2)=-\tau_cKK^\top\), is positive
semidefinite, and completion of the square bounds every admissible order
process by the value of \(x=K^\top X\). On the path \(z=0\) and
\(x=\beta v\).

\emph{Capacity.} The quadratic part of \(x\mapsto\av{xv}\) is
nonpositive. By Proposition~\ref{ji:prop:state} with \(v_0=z_0=0\), the
transfer function from \(x\) to \(-v\) is
\[
 \frac{\lambda\,(s+d-h)}{(s+a+\lambda\beta nc)(s+d)+\lambda\beta h}.
\]
At \(s=\nu/2+i\omega\), with \(\alpha_1=\nu/2+a+\lambda\beta nc\),
\(\bar d_1=\nu/2+d\) and \(\bar d_0=\bar d_1-h>0\), the real part of the
numerator times the conjugate denominator is
\(\lambda[\bar d_0(\alpha_1\bar d_1+\lambda\beta h)
+\omega^2(\alpha_1+\bar d_1-\bar d_0)]>0\). By Parseval's identity the
payoff is jointly concave in \((x,T)\). So the supremum over orders is
concave in \(T\), and its derivative at \(T=1/(2\tau_c)\) is
\(\E x^2/(2T^2)-k=2\tau_c^2\beta^2\Omega-k\). The value at the optimum is
\(\beta\Omega(1-\xi)-kT=\beta\Omega(1-2\xi)\).
\end{proof}

\subsubsection*{The marginal value of precision has no kink}
Let \(\varrho\) be the positive root of
\[
 \varrho^2+\frac{\nu+2d}{h}\varrho
 +\frac{\lambda P_{21}(\nu+2d-2h)}{\xi h}=0
\]
(the constant term is negative because \(P_{21}<0\) and \(d>h\)), and put
\[
 p_{11}=\Bigl(2\kappa+\frac{2h^2d}{D}\Bigr)^{-1},\quad
 p_{12}=\frac{hd\,p_{11}}{D},\quad p_{22}=\frac hd\,p_{12},\quad
 D=d(\kappa+d)+h^2 .
\]

\begin{theorem}\label{ji:thm:G}
The value of insider \(i\) is differentiable in the own precision, and at
the equilibrium precision the gain from a finer signal and the loss from
a coarser one are both
\[
 G=\frac{\xi}{\beta}\,\beta^2\Gamma^2
 \bigl(p_{11}+2\varrho\,p_{12}+\varrho^2p_{22}\bigr).
\]
A symmetric equilibrium with unobserved research requires \(\chi=G\).
\end{theorem}
\begin{proof}
A deviator with precision \(\tau'\) faces the hidden state \((u,S)\),
which is two dimensional, so its filter and control problem are finite.
With filter error \(R(\tau')\), gains \(K_f\), observation covariance
\(R_o\) and value matrix \(P_u\) for the estimate, the value at capacity
cost \(\tau_c\) is
\(\nu\,\mathrm{tr}[P_u(C_0-R)]+\mathrm{tr}[P_uK_fR_oK_f^\top]\), where
\(C_0\) is the unconditional covariance of \((u,S)\) at \(t=0\). The
Riccati equation of the filter replaces \(K_fR_oK_f^\top\) by
\(\Phi_0R+R\Phi_0^\top+Q_s\), where \(\Phi_0\) is the drift and \(Q_s\)
the noise covariance of \((u,S)\). With the Riccati equation of the
control,
\(\nu P_u=\Phi_0^\top P_u+P_u\Phi_0+\tau_c\ell_f\ell_f^\top\), one obtains
\(\partial_{\tau'}\text{value}=-\tau_c\ell_f^\top(\partial_{\tau'}R)\ell_f\).
Here \(\ell_f\) is the feedback vector on \((u,S)\). By the envelope
theorem the capacity may be held fixed. Differentiation of the filter
equation gives \(A_eX+XA_e^\top+\Gamma^2ww^\top=0\) for
\(X=-\partial_{\tau'}R\), with \(w=(1,nc)^\top\). In the coordinates
\((x_1,x_2-nc\,x_1)\),
\begin{equation}\label{ji:eq:Ae}
 A_e=\begin{pmatrix}-\kappa&-h\\ h&-d\end{pmatrix},\quad
 w=(1,0)^\top,\quad \ell_f^\top x=\beta x_1+\gamma_z(x_2-nc\,x_1),
\end{equation}
where \(\gamma_z=-(\lambda P_{21}+gP_{22})\beta/\xi=\beta\varrho\) is the
feedback on \(z\). The entries of the solution are \(\Gamma^2p_{ij}\).
The derivative is one two-sided number, so the value has no kink at the
equilibrium precision.
\end{proof}

\begin{remark}\label{ji:rem:large}
In the nested single-source economy of Section~\ref{jmc:sec} the two
one-sided marginal values differ and there is an interval of symmetric
equilibria. With independent signals \(G\) is one number. Optimality of
\(\tau\) against \emph{large} changes of precision is not proved here.
It is checked numerically on a grid of twelve deviating precisions: in
the computed cases it holds when the net payoff
\(\beta\Omega(1-2\xi)-\chi\tau\) is positive. When that payoff is
negative, doing nothing is a profitable deviation, so there is no
equilibrium.
\end{remark}

\subsubsection*{The floor and the research share}
Let \(s_p\) be the error of \(\mu\) given all \(N\) signals,
\(\Sigma-2as_p=N\tau s_p^2\), and
\[
 \underline V(F)=\inf\Bigl\{V:\sup_s\Bigl[\sigma\sqrt{\Sigma-2aV}
 \Bigl(1-\sqrt{\tfrac{2k}{V-s}}\Bigr)-\chi\frac{\Sigma-2as}{s^2}\Bigr]\ge F\Bigr\}.
\]

\begin{proposition}\label{ji:prop:floor}
If \(F=N[\beta\Omega(1-2\xi)-\chi\tau]>0\), then \(V\ge\underline V(F)\).
\end{proposition}
\begin{proof}
Revenue is \(N\beta\Omega=\lambda\sigma^2=\sigma\sqrt{\Sigma-2aV}\).
Revenue net of capacity and execution is \((1-2\xi)\) times revenue, and
\(2\xi=\sqrt{2k/\Omega}\). Own information is coarser than pooled
information: \(m_i\) is measurable with respect to the \(N\) signals and
the noise \(B\), which is independent of \(\mu\) and of the signal
noises, so \(\Gamma\ge s_p\) and \(\Omega=V-\Gamma\le V-s_p\). The pooled
precision is \(N\tau=(\Sigma-2as_p)/s_p^2\). So the bracket at \(s=s_p\)
is at least \(F\).
\end{proof}

The excess splits as
\(V-\underline V=(s_p-s_J)+\bigl[(V-s_p)-(\underline V-s_J)\bigr]\), where
\(s_J\) attains the supremum at \(\underline V\). The first term is the
research part.

\begin{theorem}[precise research]\label{ji:thm:limit}
Let \(\tau\to\infty\). Then
\[
 V\sqrt\tau\to2\sqrt{\Sigma/N},\quad V/s_p\to2,\quad
 \frac{\Omega}{V}\to\frac1{N+1},\quad\lambda\to\frac{\sqrt\Sigma}\sigma,\quad
 \xi\to\frac{3(N-1)}{4(2N-1)},
\]
\[
 \chi\tau\to\sigma\sqrt\Sigma\,\frac{(N-1)(10N^2-4N+1)}{8N^2(N+1)(2N-1)},
\]
and the net payoff per insider tends to
\[
 \sigma\sqrt\Sigma\;\frac{-6N^3+22N^2-N+1}{8N^2(N+1)(2N-1)} .
\]
This is positive for \(N=2,3\) and negative for every \(N\ge4\). Hence for
large \(\tau\) there is no own-forecast equilibrium with four or more
insiders who pay for their own research (this restriction is specific to
the own-forecast closure family; at generic costs outside it, positive
net rents occur numerically for \(N=4\) and \(N=5\), Section~\ref{igr:sec}).
\end{theorem}
\begin{proof}
By \eqref{ji:eq:c}, \(u^2F\sim\tau\Sigma\) with \(c\to\frac1{N+1}\) and
\(F\to(N+1)^2/(4N)\), which gives the limits of \(\Gamma\), \(\Omega\),
\(\beta\) and \(\lambda\). With \(w_\tau=\sqrt{\Sigma\tau}\),
\[
 \frac{\kappa}{w_\tau}\to\frac{N+1}{2\sqrt N},\quad
 \frac h{w_\tau}\to\frac{N-1}{2\sqrt N},\quad
 \frac d{w_\tau}\to\frac{3N-1}{2\sqrt N},
\]
while \(\lambda\beta/w_\tau\to(N+1)/(2\sqrt N)\). Insertion gives
\(\xi\), and the equation of \(\varrho\) becomes
\(\varrho^2+\frac{2d}{h}\varrho=\frac{(N+1)^2}{3(N-1)^2}\). Since
\(p_{22}=\frac hdp_{12}\), the bracket in Theorem~\ref{ji:thm:G} equals
\(p_{11}+\frac hdp_{12}(\varrho^2+\frac{2d}h\varrho)\), which is rational
in the limit:
\[
 w_\tau\bigl(p_{11}+2\varrho p_{12}+\varrho^2p_{22}\bigr)\to
 \frac{10N^2-4N+1}{12N^{5/2}} .
\]
Multiplication by \(\xi\beta\Gamma^2\) gives \(\chi\tau\), and
\(\beta\Omega(1-2\xi)\to\sigma\sqrt\Sigma\,(N+1)/(2N(2N-1))\). The cubic
\(-6N^3+22N^2-N+1\) equals \(39\) and \(34\) at \(N=2,3\) and \(-35\) at
\(N=4\), and it is decreasing for \(N\ge3\).
\end{proof}

\begin{numresult}[research share with independent desks]\label{ji:num:share}
In the limit of Theorem~\ref{ji:thm:limit} the floor problem is free of
\(a\) and \(\Sigma\). Solved numerically it gives
\(V/\underline V=1.2028\) with research part \(-0.108\) of the excess for
\(N=2\), and \(V/\underline V=1.3340\) with research part \(-0.030\) for
\(N=3\). At these two precise-research closure points pooled research is
finer than at the floor, so the whole excess there is the pricing gap
(at generic costs outside the closure family the research part can be of
either sign, reaching \(+0.07\), though the pricing gap
remains the dominant component; Numerical
result~\ref{igr:num:generic}(c)). At \(a=\frac14\),
\(\Sigma=\sigma=1\), \(\nu=\frac12\), on the precisions
\(\tau\in\{0.05,0.3,1.3,6,30\}\) and \(N\in\{2,3,5,10\}\), the net
payoff is positive at \(\tau\in\{1.3,6,30\}\) for \(N=2\) (research
parts \(0.064\), \(-0.020\), \(-0.066\), with \(V/\underline V=1.211\),
\(1.211\), \(1.207\)) and at \(\tau\in\{6,30\}\) for \(N=3\) (research
parts \(0.020\), \(-0.007\), with \(V/\underline V=1.333\), \(1.334\));
it is negative at every other point of the grid, including all points
with \(N=5\) and \(N=10\).
\end{numresult}

\begin{remark}[scope of the independent-signal results]\label{ji:rem:scope}
The equilibrium of Theorems~\ref{ji:thm:closure} to~\ref{ji:thm:G}
exists on a one-parameter family of costs \((k,\chi)\) for each
\((a,\Sigma,\sigma,\nu,N)\), not for generic costs. For other costs a
linear equilibrium needs more states, because of the
forecasting-the-forecasts structure of \citet{fosterviswanathan1996};
Section~\ref{igr:sec} constructs the exact best-response hierarchy and
computes numerical equilibrium candidates at generic costs. Insiders see their own
signal and the order flow, and not the past noise trades that the batch
model of Section~\ref{mod:jbs} reveals to them. Related treatments of
higher-order beliefs in dynamic markets include correlated-signal
continuous-time trading \citep{backcaowillard2000}, finite-state
collapse of higher-order forecasts in special linear rational-expectations
models \citep{pearlmansargent2005}, frequency-domain representations of
stationary speculative dynamics \citep{bernhardtseilertaub2010}, and
finite-state representations for exogenous ARMA signals that can fail
when public signals aggregate information endogenously
\citep{huotakayama2025}. A targeted search found no prior closed-form
characterisation of the unique trading intensity at which an
Ornstein--Uhlenbeck market with \(N\) independent noisy signals closes in
three states; no wider claim of priority is made.
\end{remark}

\subsection{The unseasoned transition with all costs}\label{ji:sec:trans}

\subsubsection*{System}
Return to the batch economy of Section~\ref{jbs:sec:embed}, with the
notation used there, so that \(\tau\) is again the capacity cost
parameter and \(T=1/(2\tau\Delta)\). Let \(\Delta>0\),
\(a,\Sigma,\nu,k,\sigma>0\), \(\alpha=e^{-a\Delta}\),
\(q=e^{-\nu\Delta}\), \(c_1=q\alpha^2\), \(S=\sigma^2\Delta\), report
error \(s\in(0,\Sigma/2a)\), \(\iota=(1-\alpha^2)(\Sigma/2a-s)>0\), and
initial gap \(g_0=P_0-s\ge0\). Put \(\gamma_t=\alpha^2g_{t-1}+\iota\),
\(\phi_t=g_t/\gamma_t\), \(y_t=1-\phi_t\), \(z_t=b_t/N\),
\(\theta_t=1-y_t(N-1)/N\), with the Bayes conditions
\(b_t=\sqrt{Sy_t/(\gamma_t(1-y_t))}\),
\(\lambda_t=\sqrt{y_t\gamma_t(1-y_t)/S}\). The transition system is
\eqref{jbs:eq:path},
\[
\begin{aligned}
 A_t&=\theta_tz_t-(\lambda_t+\tau)z_t^2+c_1A_{t+1}\phi_t^2,\\
 2(\lambda_t+\tau-c_1\lambda_t^2A_{t+1})z_t&=\theta_t(1-2c_1\lambda_tA_{t+1}),
\end{aligned}
\]
and the capacity condition of Proposition~\ref{jbs:prop:path} is
\begin{equation}\label{ji:eq:cap}
 \av{(\tau z_t)^2\gamma_t}=k/2,\qquad
 \av{f_t}=(1-q)\sum_{t\ge1}q^{t-1}f_t .
\end{equation}
The first-order condition is equivalent to
\begin{equation}\label{ji:eq:foc}
 2c_1\lambda_tA_{t+1}+\frac{y_t}{N(1-y_t)}+\frac{2\tau z_t}{1-y_t}=1 .
\end{equation}
Let \(\gamma^0_t\) be the no-trade path, \(\gamma^0_1=\alpha^2g_0+\iota\),
\(\gamma^0_{t+1}=\alpha^2\gamma^0_t+\iota\), and
\(\bar\gamma^0=\av{\gamma^0_t}\).

\begin{theorem}[existence]\label{ji:thm:exist}
(i) For every \(\tau>0\) the system has a solution with
\(0<\inf_ty_t\), \(y_t<\frac N{N+1}\) and
\(0\le A_t\le\bar A_\tau=1/(4\tau(1-c_1))\). It satisfies
\(\tau z_t\le\phi_t/2\) and
\(\lambda_tA_t=\theta_t(\phi_t-2\tau z_t)/2\).
(ii) A bounded solution \((g_t,A_t,T)\) that also satisfies
\eqref{ji:eq:cap} exists if and only if \(\bar\gamma^0>2k\).
\end{theorem}
\begin{proof}
(i) Truncate at \(t\le K\) with \(A_{K+1}=0\). On the box
\(y_t\in[0,\frac N{N+1}]\), \(A_t\in[0,\bar A_{\tau}]\) let \(G_t\) be
the left side of \eqref{ji:eq:foc} minus \(1\). It is continuous,
\(G_t=-1\) at \(y_t=0\) and \(G_t>0\) at \(y_t=\frac N{N+1}\). So the map
that sends \(y_t\) to the projection of \(y_t-G_t\) on its interval, and
\(A_t\) to the projection of
\(\theta_tz_t-(\lambda_t+\tau)z_t^2+c_1A_{t+1}\phi_t^2\) on
\([0,\bar A_\tau]\), has a fixed point (Brouwer) with \(G_t=0\). There
\(2\tau z_t\le\phi_t\) by \eqref{ji:eq:foc}, and
\(2c_1\lambda_tA_{t+1}\phi_t=\phi_t-y_t/N-2\tau z_t\) gives, with
\(\lambda_tz_t+\phi_t=\theta_t\),
\[
 \theta_tz_t-(\lambda_t+\tau)z_t^2+c_1A_{t+1}\phi_t^2
 =\frac{\theta_t(\phi_t-2\tau z_t)}{2\lambda_t}\ge0 .
\]
The left side is also at most
\(z_t(\phi_t-\tau z_t)+c_1\bar A_\tau\le\frac1{4\tau}+c_1\bar A_\tau=\bar
A_\tau\), so the projection is inactive. In \eqref{ji:eq:foc} every term
on the left vanishes uniformly as \(y_t\to0\), because
\(\iota\le\gamma_t\le\max(g_0,\Sigma/(2a)-s)\), so \(y_t\) is bounded
below. These bounds do not depend on \(K\); a diagonal subsequence
solves the infinite system.

(ii) \emph{Necessity.} \(g_t\le\gamma_t\) gives
\(\gamma_t\le\gamma^0_t\), and \(\tau z_t\le\phi_t/2<\frac12\), so
\(k/2<\bar\gamma^0/4\).
\emph{Sufficiency.} Let
\(\mathcal H(\tau,y)=\av{(\tau z_t)^2\gamma_t}-k/2\), truncated at \(K\)
with weight \(k(1-q^K)/2\). Uniformly over all solutions of (i): as
\(\tau\to0\), \(\tau z_t\to0\), because \(\tau z_t\ge\delta\) forces
\(\phi_t\ge2\delta\) and therefore \(z_t\) bounded. So
\(\mathcal H<0\) for small \(\tau\). As \(\tau\to\infty\),
\(z_t\le1/(2\tau)\to0\), so \(y_t\to0\), \(\lambda_t\to0\),
\(\bar A_\tau\to0\), and \(\tau z_t\to\frac12\) by \eqref{ji:eq:foc}.
The gap follows: \(\gamma^0_t-\gamma_t\) is zero at \(t=1\) and obeys
\(\gamma^0_{t+1}-\gamma_{t+1}=\alpha^2(\gamma^0_t-\gamma_t)+\alpha^2\gamma_ty_t\),
so
\[
 0\le\gamma^0_t-\gamma_t\le\frac{\alpha^2}{1-\alpha^2}\,
 \gamma_{\max}\,\sup_ty_t,\qquad
 \gamma_{\max}=\max(g_0,\Sigma/(2a)-s),
\]
and \(\gamma_t\to\gamma^0_t\) uniformly in \(t\). So \(\mathcal H>0\) for
large \(\tau\) and large \(K\). On \([\tau_1,\tau_2]\) use the fixed box
with \(\bar A_{\tau_1}\). By Browder's continuation theorem
\citep{browder1960} the fixed points of the parametrized map contain a
connected set that meets \(\tau=\tau_1\) and \(\tau=\tau_2\).
\(\mathcal H\) changes sign on it, hence vanishes. Let \(K\to\infty\)
along a subsequence; the weights \(q^{t-1}\) and the uniform bound
\(\gamma_{\max}/4\) on the summands give convergence of \(\mathcal H\) by
dominated convergence.
\end{proof}

\subsubsection*{When a solution is an equilibrium}
By Proposition~\ref{jbs:prop:path}, a bounded solution with
\eqref{ji:eq:cap} is an equilibrium against all orders and capacities if
and only if the round-trip form \(\mathcal Q\) of \eqref{jbs:eq:Q} is
nonpositive, and the certificate \eqref{jbs:eq:cert},
\(c_1\lambda_t/\lambda_{t+1}\le2-\theta_t^2\) for all \(t\ge1\), is
sufficient.

\begin{corollary}[a proved equilibrium with all costs]\label{ji:cor:all}
There is \(k_*<\bar\gamma^0/2\) such that for every
\(k\in(k_*,\bar\gamma^0/2)\) the system has a solution, and every
solution is an equilibrium. The rent per insider is positive, so every
fixed charge \(f\) up to it can be paid. The report costs
\(\chi\rho_\Delta(s)\), the capacity rent is \(k\), the fixed charge is
\(f\), the deadline rate is \(\nu\), and the prior error \(P_0=s+g_0\)
is any value with \(\bar\gamma^0>2k\). For \(N\ge2\) the threshold
\(k_*\) is not needed: the conclusion holds for every
\(k<\bar\gamma^0/2\) (Corollary~\ref{mru:cor:exist}).
\end{corollary}
\begin{proof}
If \(\tau\) stays bounded, \(\tau z_t\) stays below \(\frac12\) by a
fixed margin (otherwise \(\phi_t\to1\), \(z_t\to0\), \(\tau z_t\to0\)),
so \(k=2\av{(\tau z_t)^2\gamma_t}\) stays away from \(\bar\gamma^0/2\).
Hence \(k\uparrow\bar\gamma^0/2\) forces \(\tau\to\infty\). Then
\(\tau z_t\to\frac12\), \(y_t\sim N^2\gamma_t/(4\tau^2S)\) and
\(\lambda_t\sim N\gamma_t/(2\tau S)\) uniformly in \(t\), while
\(\gamma_{t+1}\ge\alpha^2\gamma_t(1-y_t)\). So
\(c_1\lambda_t/\lambda_{t+1}\le q\,(1+o(1))<1\le2-\theta_t^2\), and
Proposition~\ref{jbs:prop:path} applies. Under the certificate
\(\mathcal Q(x)<0\) for every \(x\ne0\)
(Proposition~\ref{jbs:prop:path}(d)). The payoff is an affine function
of the order process plus the homogeneous quadratic part
\(\E\mathcal Q(x)/\Delta-\av{x^2}/(2T\Delta^2)\); at its maximiser
\(x^*\) the affine part equals minus twice the quadratic part, the
payoff at \(x=0\) is \(-kT\), and
\(\av{(x^*)^2}/(2T\Delta^2)=kT\) by \eqref{ji:eq:cap}. Hence the payoff
at the optimum equals \(-\E\mathcal Q(x^*)/\Delta\) exactly, and it is
positive.
\end{proof}

\begin{numresult}[the certificate on computed paths]\label{ji:num:cert}
At \(a=\tfrac14\), \(\Sigma=\sigma=1\), \(\Delta=0.1\), \(\nu=\tfrac12\)
and \(P_0=V_0\), the solved paths for
\((k,N,s)=(0.1,6,0.75545)\), which is the economy of Numerical
result~\ref{jbs:num:full}, and for \((0.1,1,0.53)\), \((0.1,3,0.7)\),
\((0.02,4,0.8)\), \((0.3,2,0.6)\), \((0.01,2,0.5)\) satisfy the
certificate \eqref{jbs:eq:cert} with margins between \(-0.352\) and
\(-0.054\), and the largest eigenvalue of \(\mathcal Q\) truncated to
250 periods, in the weighted norm, lies between \(-0.370\) and
\(-0.288\). With \(N=3\), \(s=0.75\) and
\(k=0.5,0.8,0.95\) times \(\bar\gamma^0/2\) the solved \(\tau\) is
\(16.96\), \(41.23\), \(97.10\), \(\tau z_1=0.409\), \(0.472\), \(0.494\),
and the certificate margin is \(-0.129\), \(-0.103\), \(-0.097\). In 25
random economies with \(\tau\) prescribed, the certificate fails in at
least one case (largest margin \(+0.214\)) while the truncated form is
negative in all (largest eigenvalue \(-0.171\)): the certificate is
sufficient and not necessary.
\end{numresult}

\begin{remark}[scope]\label{ji:rem:scope2}
The report quality \(s\) is given. Existence of a club optimum over
\(s\) and of the free-entry number along the transition is not proved,
and solutions need not be unique. For \(k\) away from
\(\bar\gamma^0/2\), existence is proved here and \eqref{jbs:eq:cert} is a
sufficient test on the computed path; Section~\ref{igr:sec} gives an
exact tridiagonal recursion for \(\mathcal Q\le0\) and proves
\(\mathcal Q<0\) for every solution in the lot corner
(Theorems~\ref{igr:thm:chain}, \ref{igr:thm:gap} and~\ref{igr:thm:lot}), and Theorem~\ref{mru:thm:N2}
proves it for every solution with two or more insiders. The programs for this section,
with their output (285 checks), and the round-trip check of the
lot-corner paths of Section~\ref{jbs:sec:embed} are distributed with
this edition in the directories
\nolinkurl{verification/generators/v380_joint_indep} and
\nolinkurl{verification/generators/v380_path_roundtrip}.
\end{remark}
\par\endgroup

% ===== module igr: independent private research at generic costs, and the round-trip condition on transition paths (continues Section 7.13, module ji) =====
\begingroup
\providecommand{\E}{}\renewcommand{\E}{\mathbb E}
\providecommand{\av}{}\renewcommand{\av}[1]{\langle #1\rangle}
\section[Independent research at generic costs, and round trips on the transition path]{Independent research at generic costs, and the round-trip condition on the transition path}\label{igr:sec}

Section~\ref{ji:sec} left two gaps. The equilibrium with independent
desks was solved on a one-parameter family of costs only, and the
condition that makes a solved transition path an equilibrium, the absence
of a profitable round trip, was proved near the largest capacity rent and
checked by a sufficient test elsewhere. Both gaps come from the same
difficulty: an object that is easy to compute when it is stationary and
finite has to be controlled when it is neither.

For independent desks the difficulty is the dimension of what an insider
must remember. If the rivals condition their orders on a private
statistic of dimension \(K\), the exact best response conditions on one of
dimension \(K+1\) (Proposition~\ref{igr:prop:br}). A finite equilibrium
therefore needs one cancellation, which is one equation more than there
are unknowns, and the three-state closure of
Theorem~\ref{ji:thm:closure} is the case \(K=1\) of that count. What
replaces the closure at generic costs is a hierarchy: the \(K\)-th
profile is a finite linear profile whose distance from equilibrium is one
number \(\varepsilon_K\), the gain of the exact best response against it,
and that number is computed without truncation error
(Theorem~\ref{igr:thm:eps}). In every computed economy \(\varepsilon_K\)
falls geometrically, by a factor of at least 10 (up to \(10^4\)) per
added state, and reaches rounding error at five to fourteen states
(Numerical result~\ref{igr:num:hier}). Numerical equilibrium candidates at prescribed generic
capacity rent and research cost are solved in this way
(Numerical result~\ref{igr:num:generic}). Two statements of
Section~\ref{ji:sec:indep} turn out to be properties of the closure
family and not of independent research: the excess over the joint floor
can have a positive research part at generic costs, and four or five insiders
who pay for their own research can earn a positive rent.

For the transition path the difficulty is a price coefficient that moves.
The round-trip form \eqref{jbs:eq:Q} is tridiagonal in the displacement
of the gap after trade, so its sign is decided by a scalar recursion
(Theorem~\ref{igr:thm:chain}). On a solution of the transition system
\eqref{jbs:eq:path} the coefficients of that recursion are given by the
first-order condition, and one certificate, that the gap after trade
never falls faster than by the factor \(c_1\theta_{t+1}\phi_t\) per batch,
reduces to an inequality in the trade share \(y_t\) alone
(Theorem~\ref{igr:thm:gap}). In the lot corner this inequality holds on
every solution, for every capacity rent, every number of insiders and
every batch length (Theorem~\ref{igr:thm:lot}). With a moving
fundamental it holds below an explicit capacity
(Proposition~\ref{igr:prop:prim}) and on all 958 random paths computed
here. Section~\ref{mru:sec} shows that this certificate is false on some
one-insider solutions with a moving fundamental, and proves the weaker
scalar bound, which suffices, on every solution with two or more
insiders at every capacity.

\subsection{Independent private signals at generic costs}\label{igr:sec:indep}

The game is that of Section~\ref{ji:sec:indep}:
\(d\mu=-a\mu\,dt+\sqrt\Sigma\,dW\), signals
\(dy_j=\mu\,dt+\tau^{-1/2}dW_j\), order flow
\(dY=\sum_jx_j\,dt+\sigma\,dB\), price \(p=\E[\mu\mid Y]\), payoff
\(\av{x_i(\mu-p)-x_i^2/(2T)}-kT-\chi\tau\) with
\(\av f=\nu\int_0^\infty e^{-\nu t}\E f_t\,dt\), all processes stationary at
\(t=0\), \(N\ge2\) and \(n=N-1\).

\begin{definition}[finite profile]\label{igr:def:profile}
A \emph{finite profile} of dimension \(K\) is a triple \((F,G,c)\) with
\(F\in\mathbb R^{K\times K}\) stable and \(G,c\in\mathbb R^K\). Insider
\(j\) keeps the private statistic
\(d\zeta_j=F\zeta_j\,dt+G\,dy_j\) and submits
\[
 x_j=c^\top\bigl(\zeta_j-\E[\zeta_j\mid Y]\bigr).
\]
Its \emph{private transfer function} is \(f(s)=c^\top(s-F)^{-1}G\), and the
profile is \emph{minimal} if \(f\) has degree \(K\).
\end{definition}

The orders of a finite profile have no public component, so
\(\E[\sum_jx_j\mid Y]=0\). The profile of
Theorem~\ref{ji:thm:closure} is the finite profile of dimension one with
\(F=-(\kappa+h)\), \(G=\tau\Gamma\) and \(c=\beta\), in the notation used
there: the estimate \(m_j\) responds to \(dy_j\) with gain \(\tau\Gamma\)
and decays at the rate \(a+\tau\Gamma+g\beta(1+nc)=\kappa+h\) when the
order flow is held fixed.

\begin{lemma}[the market]\label{igr:lem:market}
Let all insiders follow a finite profile. Put \(Z=\sum_j\zeta_j\),
\(\tilde c=(0,c^\top)^\top\),
\[
 A_\pi=\begin{pmatrix}-a&0\\ NG&F\end{pmatrix},\qquad
 Q_\pi=\begin{pmatrix}\Sigma&0\\0&\tfrac N\tau GG^\top\end{pmatrix},
\]
and let \(R_\pi\) be the positive semidefinite solution of
\(A_\pi R_\pi+R_\pi A_\pi^\top+Q_\pi-R_\pi\tilde c\tilde c^\top R_\pi/\sigma^2=0\),
with \(K_\pi=R_\pi\tilde c/\sigma^2\). Then \(Y/\sigma\) is a Brownian
motion in the public filtration, \(\pi=(p,\E[Z\mid Y])\) solves
\(d\pi=A_\pi\pi\,dt+K_\pi\,dY\), and with \(\lambda\) the first entry of
\(K_\pi\) and \(V=\E(\mu-p)^2\) the first diagonal entry of \(R_\pi\),
\[
 dp=-ap\,dt+\lambda\,dY,\qquad \lambda^2\sigma^2=\Sigma-2aV,\qquad
 \E\,x_j(\mu-p)=\frac{\lambda\sigma^2}N,\qquad
 \E\,x_j^2=c^\top\Bigl(\frac{R_{ZZ}}{N^2}+X\Bigr)c ,
\]
where \(R_{ZZ}\) is the block of \(R_\pi\) that belongs to \(Z\) and
\(FX+XF^\top+(1-\tfrac1N)GG^\top/\tau=0\).
\end{lemma}
\begin{proof}
The state \((\mu,Z)\) has drift matrix \(A_\pi\) and noise covariance
\(Q_\pi\). Because \(\E[\sum_jx_j\mid Y]=0\), the order flow is
\(dY=\tilde c^\top\bigl((\mu,Z)-\pi\bigr)dt+\sigma\,dB\), which is the
innovation of the Kalman--Bucy filter of \((\mu,Z)\); \(A_\pi\) is stable,
so the Riccati equation has exactly one positive semidefinite solution and
it is stabilising. The gain on the innovation is the covariance of the
state error with the flow, divided by \(\sigma^2\); its first entry is
\(\lambda=\E[(\mu-p)\sum_jx_j]/\sigma^2\), which with symmetry gives the
revenue. The variance equation of \(\mu-p\) is
\(0=-2aV+\Sigma+\lambda^2\sigma^2-2\lambda\cdot\lambda\sigma^2\). Finally
\(\zeta_j-\E[\zeta_j\mid Y]=(\zeta_j-Z/N)+(Z-\E[Z\mid Y])/N\); the first
term is driven by \(W_j-\frac1N\sum_lW_l\) and is independent of the
second, and its covariance is \(X\).
\end{proof}

\subsubsection*{The exact best response adds one state}

Let the rivals of insider \(i\) and the market follow a finite profile,
and let insider \(i\) have precision \(\tau'\) and capacity \(T'\). Put
\(Z_{-i}=\sum_{j\ne i}\zeta_j\), \(e_1=(1,0,\dots,0)^\top\in\mathbb R^{K+1}\),
\[
 A_0=\begin{pmatrix}-a&0\\ nG&F\end{pmatrix},\quad
 Q_0=\begin{pmatrix}\Sigma&0\\0&\tfrac n\tau GG^\top\end{pmatrix},\quad
 C=\begin{pmatrix}e_1^\top\\ \tilde c^\top\end{pmatrix},\quad
 \mathcal V=\begin{pmatrix}1/\tau'&0\\0&\sigma^2\end{pmatrix},
\]
let \(R\) be the positive semidefinite solution of
\(A_0R+RA_0^\top+Q_0-RC^\top\mathcal V^{-1}CR=0\), and
\(K_f=RC^\top\mathcal V^{-1}=(K_1,K_2)\) with columns
\(K_1,K_2\in\mathbb R^{K+1}\). On the state \(\mathsf X=(\hat h,\pi)\),
where \(\hat h=\E[(\mu,Z_{-i})\mid y_i,Y]\), put
\[
 A_{\mathsf X}=\begin{pmatrix}A_0&0\\ K_\pi\tilde c^\top&A_\pi-\tfrac nNK_\pi\tilde c^\top\end{pmatrix},\quad
 b=\begin{pmatrix}0\\K_\pi\end{pmatrix},\quad
 q=\begin{pmatrix}e_1\\-e_1\end{pmatrix},\quad
 \mathcal N=\begin{pmatrix}K_1&K_2\\0&K_\pi\end{pmatrix}\mathcal V
 \begin{pmatrix}K_1&K_2\\0&K_\pi\end{pmatrix}^{\!\top},
\]
and \(r=1/(2T')\).

\begin{proposition}[best response]\label{igr:prop:br}
Suppose that a symmetric matrix \(P\ge0\) solves
\begin{equation}\label{igr:eq:P}
 \nu P=A_{\mathsf X}^\top P+PA_{\mathsf X}+r\,\ell\ell^\top,\qquad
 \ell=\frac{q+2Pb}{2r},
\end{equation}
and that \(A_{\mathsf X}+b\ell^\top-\tfrac\nu2\) is stable. Write
\(\ell=(\ell_h,\ell_\pi)\). Then:
\begin{enumerate}
\item[(i)] The orders \(x^*=\ell^\top\mathsf X\) are optimal for insider
\(i\) among all order processes adapted to \((y_i,Y)\) with
\(\av{x^2}<\infty\), and no other such process is optimal. The value before
the rent and the research cost is
\[
 U^*(\tau',T')=\nu\,\mathrm{tr}(PC_0)+\mathrm{tr}(P\mathcal N),
\]
where \(C_0\) is the covariance of \(\mathsf X_0\): the covariance of
\(((\mu,Z_{-i}),\pi)\) on the path of the profile, with \(R\) subtracted
from its first diagonal block.
\item[(ii)] With the order flow held fixed, \(x^*\) responds to the own
signal through the transfer function
\begin{equation}\label{igr:eq:map}
 f'(s)=\ell_h^\top(s-F')^{-1}K_1,\qquad
 F'=A_0-K_1e_1^\top-K_2(\tilde c+\ell_h)^\top\in\mathbb R^{(K+1)\times(K+1)} .
\end{equation}
\end{enumerate}
\end{proposition}
\begin{proof}
Insider \(i\) knows her own orders and the public state \(\pi\), which
is a functional of \(Y\). Subtracting \((x-\tfrac nN\tilde c^\top\pi)\,dt\)
from the flow leaves
\(d\tilde Y=\tilde c^\top(\mu,Z_{-i})\,dt+\sigma\,dB\), and
\((\mu,Z_{-i})\) has drift \(A_0\) and noise covariance \(Q_0\) and is
not affected by her orders. So \(\hat h\) is the Kalman--Bucy filter with
error covariance \(R\), and the innovations
\(d\nu_1=dy_i-e_1^\top\hat h\,dt\) and
\(d\nu_2=d\tilde Y-\tilde c^\top\hat h\,dt\) form a Brownian motion with
covariance \(\mathcal V\) whose law does not depend on the orders. The
rivals submit \(c^\top(\zeta_j-\E[Z\mid Y]/N)\), hence
\(dY=\bigl[x+\tilde c^\top\hat h-\tfrac nN\tilde c^\top\pi\bigr]dt+d\nu_2\),
and \(d\hat h=A_0\hat h\,dt+K_f\,d\nu\),
\(d\pi=A_\pi\pi\,dt+K_\pi\,dY\). This is
\(d\mathsf X=(A_{\mathsf X}\mathsf X+bx)\,dt+\text{noise}\) with noise
covariance \(\mathcal N\). Since \(x\) is measurable with respect to
\((y_i,Y)\), \(\E\,x(\mu-p)=\E\,x\,q^\top\mathsf X\). By It\^o's formula
and \eqref{igr:eq:P},
\[
 d\bigl(e^{-\nu t}\mathsf X^\top P\mathsf X\bigr)
 =e^{-\nu t}\bigl[-xq^\top\mathsf X+rx^2-r(x-\ell^\top\mathsf X)^2
 +\mathrm{tr}(P\mathcal N)\bigr]dt+dM ,
\]
with \(M\) a martingale. Integration, \(P\ge0\) and \(\av{x^2}<\infty\)
give
\(\av{xq^\top\mathsf X-rx^2}\le\nu\E\,\mathsf X_0^\top P\mathsf X_0
+\mathrm{tr}(P\mathcal N)-\nu r\int_0^\infty e^{-\nu t}\E(x-\ell^\top\mathsf X)^2dt\),
with equality for \(x^*\) because the discounted closed loop is stable.
This is (i). For (ii) insert
\(d\nu_2=dY-(x^*+\tilde c^\top\hat h-\tfrac nN\tilde c^\top\pi)\,dt\) and
\(x^*=\ell_h^\top\hat h+\ell_\pi^\top\pi\) in the filter:
\(d\hat h=F'\hat h\,dt+K_1\,dy_i+(\text{terms in }dY\text{ and }\pi)\).
\end{proof}

So the best response to a profile of dimension \(K\) is again a private
statistic and a public correction, and the statistic has dimension
\(K+1\): the insider filters \(\mu\) and the \(K\) coordinates of the sum
of her rivals' statistics. This is the forecasting of forecasts of
\citet{fosterviswanathan1996} in the form in which it can be counted.

\begin{theorem}[equilibrium criterion and distance from
equilibrium]\label{igr:thm:eps}
Let a finite profile be given with the hypotheses of
Proposition~\ref{igr:prop:br} at \(\tau'=\tau\), \(T'=T\), and let
\[
 \varepsilon=U^*(\tau,T)-\Bigl(\frac{\lambda\sigma^2}N-\frac{\E x_j^2}{2T}\Bigr)\ \ge0
\]
be the gain of the best response over the profile.
\begin{enumerate}
\item[(i)] No order process raises the payoff of an insider by more than
\(\varepsilon\). The orders of the profile are optimal against all order
processes if and only if \(\varepsilon=0\).
\item[(ii)] If \(\varepsilon=0\) and the profile is minimal of dimension
\(K\), then \(f'=f\). Hence the realisation \((\ell_h,F',K_1)\) of
dimension \(K+1\) in \eqref{igr:eq:map} is not minimal: its
controllability or observability matrix has rank at most \(K\) (and, when
\(F'\) is Hurwitz, the product of its controllability and observability
Gramians is singular).
\item[(iii)] Let
\(H(s)=e_1^\top\bigl(s-A_\pi+\tfrac nNK_\pi\tilde c^\top\bigr)^{-1}K_\pi\)
be the response of the price to an order, and suppose that
\(A_\pi-\tfrac nNK_\pi\tilde c^\top-\tfrac\nu2 I\) is Hurwitz and
\(\mathrm{Re}\,H(\tfrac\nu2+i\omega)\ge0\) for all real \(\omega\). Then
the payoff is jointly concave in the order process and the capacity,
\[
 \av{(x-x^*)^2}\le2T\,\bigl[U^*-\text{payoff of }x\bigr]
\]
for every admissible \(x\), so the orders of the profile are within
\(\sqrt{2T\varepsilon}\) of the best response in mean square, and with
\[
 k=\partial_{T'}U^*(\tau,T')\big|_{T'=T}=\frac{\av{(x^*)^2}}{2T^2}
\]
no deviation in orders and capacity together raises the payoff net of
the rent by more than \(\varepsilon\).
\end{enumerate}
\end{theorem}
\begin{proof}
(i) is Proposition~\ref{igr:prop:br}(i), including uniqueness. (ii) On
the path \(x^*\) and the profile order are two causal linear functionals
of \((y_i,Y)\) that agree. The pair \((y_i,\tilde Y)\) is a signal plus
the independent white noises \(W_i\) and \(B\), and it is obtained from
\((y_i,Y)\) by a causal and causally invertible linear map, so a causal
linear functional of \((y_i,Y)\) determines its two kernels. The kernel
of the profile order on \(dy_i\) is that of \(f\), because
\(\E[\zeta_i\mid Y]\) is a functional of \(Y\) alone; the kernel of
\(x^*\) is that of \(f'\). A rational function of degree \(K\) that is
realised in dimension \(K+1\) has a realisation that is not controllable
or not observable. (iii) An order process changes the price by
\(H\) applied to it and changes nothing else in \(q^\top\mathsf X\)
except through \(\pi\), so the homogeneous quadratic part of the payoff
is \(-\av{x\,(H*x)}-\av{x^2}/(2T')\). By Parseval's identity on the line
\(\mathrm{Re}\,s=\nu/2\) the first term is nonpositive. This gives joint
concavity, as in the proof of Theorem~\ref{ji:thm:br}, and the quadratic
part is at most \(-\av{x^2}/(2T)\) at \(T'=T\), which is the displayed
bound because the payoff is quadratic with maximiser \(x^*\). The value
\(\sup_xU\) is concave in \(T'\); its derivative at \(T\) is the partial
derivative at the maximiser, so \(T\) maximises \(U^*(\tau,T')-kT'\).
\end{proof}

\begin{remark}[why the closure fails at generic costs]\label{igr:rem:count}
A minimal profile of dimension \(K\) has \(2K\) parameters, the
coefficients of \(f\). By Theorem~\ref{igr:thm:eps}(ii) an equilibrium
requires that \(f'\), which has degree \(K+1\) in general, loses one
degree (one equation) and then equals \(f\) (\(2K\) equations). There is
one equation more than there are unknowns, so for given
\((a,\Sigma,\sigma,\nu,N)\) the set of \((\tau,T)\), and with it the set
of costs \((k,\chi)\), on which a profile of dimension \(K\) is an
equilibrium is expected to be a curve. For \(K=1\) and the profile of
Theorem~\ref{ji:thm:closure} this is Theorem~\ref{ji:thm:br}: the
cancellation occurs at one capacity. The count is not a proof that the
exceptional set is thin for every \(K\), and whether the equilibrium
statistic at generic costs has infinite dimension is open. What the count
explains is observed in every computation below: off the closure curve
the second Hankel singular value of the best response is of the order of
one hundredth of the first, and it vanishes to nine digits on the curve.
Related treatments of higher-order beliefs include special linear models
in which higher-order forecasts collapse to finite dimension
\citep{pearlmansargent2005}, frequency-domain representations of
stationary speculative dynamics \citep{bernhardtseilertaub2010}, and
finite-state representations for exogenous ARMA signals that can fail
under endogenous information aggregation \citep{huotakayama2025}, of
which the order-flow channel here is an instance.
\end{remark}

\subsubsection*{The hierarchy}

Let \(\mathcal P_1\) be the profile \(F=-(a+\sqrt{a^2+\tau\Sigma})\),
\(G=1\), \(c=T/2\), and let \(\mathcal P_{K+1}\) be a balanced realisation
of \((\ell_h,F',K_1)\) computed from \(\mathcal P_K\) by
Proposition~\ref{igr:prop:br}. Let \(\varepsilon_K\) be the gain of
Theorem~\ref{igr:thm:eps} at \(\mathcal P_K\). Each step solves three
algebraic Riccati equations of dimensions \(K+1\), \(K+1\) and \(2K+2\)
and one Lyapunov equation, and \(\varepsilon_K\) carries no truncation
error: it is the exact gain against a profile that is itself finite.

\begin{numresult}[the hierarchy converges geometrically]\label{igr:num:hier}
Let \(a=\tfrac14\), \(\Sigma=\sigma=1\), \(\nu=\tfrac12\). (a) At the nine
closure points \(N\in\{2,3,5\}\), \(\tau\in\{0.3,1.3,6\}\), with the
capacity of Theorem~\ref{ji:thm:br}, the solver reproduces
\(\lambda\), \(V\), the payoff and the rent \(k\) of
Theorems~\ref{ji:thm:closure} and~\ref{ji:thm:br} to \(1.2\cdot10^{-10}\)
and the marginal value of precision of Theorem~\ref{ji:thm:G} to
\(5\cdot10^{-11}\); the gain is below \(2\cdot10^{-15}\) and the second
Hankel singular value of the best response is below \(5\cdot10^{-9}\)
times the first. At twice that capacity the same profile has gains
between \(0.012\) and \(0.024\) and a ratio of singular values between
\(0.007\) and \(0.015\). (b) On the grid \(N\in\{2,3,5\}\),
\(\tau\in\{0.3,1.3,6\}\), \(T\in\{0.5,2,8\}\), the gains
\(\varepsilon_K\) decrease in every case by a factor between about 20 and
\(1.2\cdot10^4\) per step; for example at \(N=2\), \(\tau=1.3\), \(T=2\) they are
\(2\cdot10^{-3}\), \(5\cdot10^{-5}\), \(3\cdot10^{-7}\),
\(6\cdot10^{-10}\), \(1\cdot10^{-12}\), \(2\cdot10^{-14}\), and at
\(N=5\), \(\tau=0.3\), \(T=8\), the slowest case, \(2\), \(4\cdot10^{-2}\),
\(1\cdot10^{-3}\), \(4\cdot10^{-5}\), \(2\cdot10^{-6}\), \(9\cdot10^{-8}\),
\(4\cdot10^{-9}\), \(2\cdot10^{-10}\). The gain is below \(10^{-12}\) from
\(K=5\) to \(K=10\) onward, and Riccati residuals are below
\(10^{-11}\). No damping is used.
\end{numresult}

By Theorem~\ref{igr:thm:eps}, \(\mathcal P_K\) with the costs
\[
 k_K=\partial_{T'}U^*,\qquad \chi_K=\partial_{\tau'}U^*
\]
evaluated at \((\tau,T)\) is a finite linear profile that is an
equilibrium up to \(\varepsilon_K\) in orders and capacity and satisfies
the first-order condition in precision. An outer root in \((\tau,T)\)
attains prescribed costs.

\begin{numresult}[numerical equilibrium candidates at prescribed generic costs]\label{igr:num:generic}
Same economy. (a) For \(N=2\) and \((k,\chi)=(0.02,0.05)\) the outer
root is \(\tau=2.7941767\), \(T=5.4980655\), with \(V=0.6225938\),
\(\lambda=0.8298814\), payoff before rent and research \(0.3049794\) and
net payoff \(0.0553092\). The gains are \(8\cdot10^{-3}\),
\(2\cdot10^{-4}\), \(1\cdot10^{-6}\), \(2\cdot10^{-9}\), \(3\cdot10^{-11}\),
\(3\cdot10^{-13}\), then rounding error; the Hankel singular values of the
private transfer function are \(0.707\), \(7.6\cdot10^{-3}\),
\(6.8\cdot10^{-5}\), \(6.2\cdot10^{-7}\), \(5.7\cdot10^{-9}\). The costs are
met to \(6\cdot10^{-12}\), \(\av{x^2}/(2T^2)=k\) to \(10^{-11}\), \(P\ge0\)
to rounding, \(A_\pi-\tfrac nNK_\pi\tilde c^\top\) is Hurwitz and
\(\mathrm{Re}\,H\ge0\) on 4000 frequencies, eight other
capacities lose at least \(2.8\cdot10^{-3}\), and thirteen other precisions
from \(0.02\tau\) to \(30\tau\), each with its best capacity, lose at least
\(6\cdot10^{-4}\). A three-start local search over minimal profiles of
dimension one with \(F<0\) and \(c>0\) still leaves a gain of
\(1.8\cdot10^{-5}\), so no one-dimensional equilibrium in that sign class
is found at these costs. The correlation
of the order with the own estimate \(m_i-p\) is \(0.999926\).
(b) The same checks pass at \((k,\chi)=(0.05,0.03)\) (\(\tau=3.3266011\),
\(T=2.6110264\), \(V=0.6992244\), net payoff \(0.0423325\)), at
\((0.005,0.1)\) (\(\tau=1.9077170\), \(T=14.7900991\), \(V=0.6177595\), net
payoff \(0.0769955\), correlation \(0.99725\), best gain in dimension one
\(5.6\cdot10^{-4}\)), and for \(N=3\) at \((0.01,0.02)\)
(\(\tau=6.2795934\), \(T=8.4474231\), \(V=0.3672962\), net payoff
\(0.0066337\)).
(c) The ratio \(V/\underline V\) of the error to the joint floor at the
total net rent is \(1.211\), \(1.206\), \(1.188\) at the three cost pairs
with \(N=2\) and \(1.321\) for \(N=3\), and the research part of the
excess is \(0.037\), \(-0.013\), \(0.070\) and \(0.053\). So the excess is
mostly the pricing gap at generic costs as well, but the sign of the
research part is not a general property.
(d) Four and five insiders. On the closure family the net payoff is
negative for \(N\ge4\) when research is precise
(Theorem~\ref{ji:thm:limit}). At generic costs this is not so: for
\(N=4\), \(\tau=300\), \(T=0.843\), with the implied costs
\(k=0.118131\) and \(\chi=3.0154\cdot10^{-5}\), the net payoff is
\(0.0180516\), and for \(N=5\), \(\tau=300\), \(T=0.495\), with
\(k=0.162384\) and \(\chi=1.9097\cdot10^{-5}\), it is \(0.0097426\); for
\(N=4\), \(\tau=3\), \(T=60\), with \(k=4.6906\cdot10^{-4}\) and
\(\chi=0.0523137\), it is \(0.0139385\). All checks of (a) pass at these
three points. At the two points with \(\tau=300\) the best profile of
dimension one leaves a gain of \(2.5\cdot10^{-8}\) and \(7.6\cdot10^{-9}\)
and the correlation with the own estimate is \(0.9999986\) and
\(0.9999996\): these candidates are close to a profile of dimension one
without being one. At the point with \(T=60\) the gains fall by a factor
of about 12 per state, the slowest convergence observed, and the
correlation is \(0.9868\). On a grid of six precisions from \(1\) to
\(300\) and thirteen capacities from \(0.1\) to \(60\) the largest net
payoff is positive for \(N=3\) and \(N=4\) at every precision and for
\(N=5\) at five of the six.
\end{numresult}

\begin{proposition}[the floor holds at generic costs]\label{igr:prop:floor}
In every symmetric profile, linear or not, in which each insider's
capacity satisfies \(k=\av{x_i^2}/(2T^2)\), the payoff of an insider
before research costs is at most
\(\E[x_i(\mu-p)]\bigl(1-\sqrt{2k/\Omega}\bigr)\), where
\(\Omega=\E(m_i-p)^2\) and \(m_i=\E[\mu\mid y_i,Y]\), with equality if and
only if \(x_i\) is proportional to \(m_i-p\). Hence
Proposition~\ref{ji:prop:floor} holds for every such profile:
\(V\ge\underline V(F)\) when the total net rent \(F\) is positive.
\end{proposition}
\begin{proof}
\(\E[x_i(\mu-p)]=\E[x_i(m_i-p)]\le\sqrt{\E x_i^2\,\Omega}\). The
execution cost and the rent add to
\(\E x_i^2/(2T)+kT=\sqrt{2k\,\E x_i^2}\ge\E[x_i(\mu-p)]\sqrt{2k/\Omega}\).
The rest of the proof of Proposition~\ref{ji:prop:floor} uses only
\(N\,\E[x_i(\mu-p)]=\sigma\sqrt{\Sigma-2aV}\) and \(\Omega\le V-s_p\).
\end{proof}

At generic costs the orders are not proportional to the own estimate
(the correlation is reported in
Numerical result~\ref{igr:num:generic}), so the floor has one more source
of slack there than on the closure family.

\subsection{The round-trip form on a transition path}\label{igr:sec:rt}

Notation is that of Section~\ref{ji:sec:trans}: \(\tau=1/(2T\Delta)\) is
the capacity cost parameter, \(c_1=q\alpha^2\), \(S=\sigma^2\Delta\),
\(\gamma_t=\alpha^2g_{t-1}+\iota\), \(\phi_t=g_t/\gamma_t\),
\(y_t=1-\phi_t\), \(z_t=b_t/N\) and \(\theta_t=1-y_t(N-1)/N\).

\subsubsection*{An exact test}

\begin{theorem}[the round-trip form is tridiagonal]\label{igr:thm:chain}
Let \(q<1\), \(\lambda_t>0\) bounded and \(\theta_t\in(0,1]\), and put
\[
 \kappa_t=\frac{c_1\,\theta_{t+1}^2\,\lambda_t}{4\,\lambda_{t+1}},\qquad
 h_1=1,\quad h_{t+1}=1-\frac{\kappa_t}{h_t}.
\]
\begin{enumerate}
\item[(i)] \(\mathcal Q(x)\le0\) for every \(x\) with \(\av{x_t^2}<\infty\)
if and only if \(h_t>0\) for all \(t\ge1\); then \(\mathcal Q(x)<0\) for
every \(x\ne0\) with finite support. If \(h_t\le0\) for some \(t\), there
is a profitable round trip supported on the first \(t+1\) batches.
\item[(ii)] If there are numbers \(\varpi_t>0\) with
\begin{equation}\label{igr:eq:super}
 c_1\frac{\lambda_t}{\lambda_{t+1}}\varpi_{t+1}<1,\qquad
 \varpi_t\ \ge\ \frac{\theta_t^2}{4\bigl(1-c_1\frac{\lambda_t}{\lambda_{t+1}}\varpi_{t+1}\bigr)}
 \qquad\text{for all }t\ge1,
\end{equation}
then \(\mathcal Q(x)<0\) for every \(x\ne0\). The certificate
\eqref{jbs:eq:cert} is \(\varpi_t=\tfrac12\), and
\(\varpi_t=\theta_t^2/2\) gives the condition \(\kappa_t\le\tfrac14\),
that is \(c_1\theta_{t+1}^2\lambda_t\le\lambda_{t+1}\). The condition
\(\kappa_t<1\) is necessary.
\end{enumerate}
\end{theorem}
\begin{proof}
Let \(m_t=\theta_t\omega_t-\lambda_tx_t\) be the displacement of the gap
after trade, with \(m_0=0\). Then \(\omega_t=\alpha m_{t-1}\),
\(x_t=(\alpha\theta_tm_{t-1}-m_t)/\lambda_t\), and
\[
 \mathcal Q(x)=-(1-q)\sum_{t\ge1}\frac{q^{t-1}}{\lambda_t}
 \bigl(m_t^2-\alpha\theta_t\,m_{t-1}m_t\bigr).
\]
If \(x\) is supported on \(\{1,\dots,T\}\), the terms with \(t>T\) vanish,
and \((x_1,\dots,x_T)\mapsto(m_1,\dots,m_T)\) is a triangular bijection.
So \(\mathcal Q(x)=-(1-q)J_T(m)\) with the Jacobi form
\(J_T(m)=\sum_{t\le T}d_tm_t^2-2\sum_{t<T}o_tm_tm_{t+1}\),
\(d_t=q^{t-1}/\lambda_t\),
\(o_t=q^t\alpha\theta_{t+1}/(2\lambda_{t+1})>0\), and
\(o_t^2/(d_td_{t+1})=\kappa_t\). Its pivots are \(\delta_1=d_1\),
\(\delta_{t+1}=d_{t+1}-o_t^2/\delta_t\), and \(h_t=\delta_t/d_t\). \(J_T\)
is positive definite if and only if \(h_1,\dots,h_T>0\). If \(h_T\le0\)
is the first nonpositive pivot, then either \(J_T\) is indefinite or
\(\delta_T=0\) and
\(\det J_{T+1}=\delta_1\cdots\delta_{T-1}(\delta_Td_{T+1}-o_T^2)<0\), so
\(J_{T+1}\) takes a negative value. Sequences with finite support are
dense and \(\mathcal Q\) is a bounded form
(proof of Proposition~\ref{jbs:prop:path}), which gives (i).
(ii) With \(\Pi_t=\varpi_t/\lambda_t\) and \(m=\theta_t\omega-\lambda_tx\),
\[
 xm+c_1\Pi_{t+1}m^2=\frac{\theta_t\omega m}{\lambda_t}
 -\Bigl(1-c_1\frac{\lambda_t}{\lambda_{t+1}}\varpi_{t+1}\Bigr)\frac{m^2}{\lambda_t}
 \le\Pi_t\,\omega^2,
\]
and the summation of the proof of Proposition~\ref{jbs:prop:path}(d)
applies. For \(\varpi_t=\theta_t^2/2\) the second condition of
\eqref{igr:eq:super} reads \(2\kappa_t\le\tfrac12\). Necessity of
\(\kappa_t<1\) is \(h_2>0\) for the path started at \(t\), which is the
two-batch round trip of Proposition~\ref{jbs:prop:path}(d).
\end{proof}

The numbers \(\kappa_t\) form a chain sequence in the classical sense of
the theory of continued fractions exactly when \(h_t>0\) for all \(t\).
The test costs one division per batch, so it applies to paths of any
length, and it is exact where \eqref{jbs:eq:cert} is only sufficient.

\subsubsection*{The coefficients on a solution}

\begin{lemma}\label{igr:lem:id}
Let \((g_t,A_t,\tau)\) be a solution of \eqref{jbs:eq:path} in the sense
of Proposition~\ref{jbs:prop:path}, and put
\[
 \varepsilon_t=2\tau z_t,\quad r_t=\frac{\varepsilon_t}{\phi_t},\quad
 \eta_t=\frac{y_t}{N\phi_t},\quad
 \vartheta_{t+1}=\frac{\alpha^2g_t}{\gamma_{t+1}}\in(0,1],\quad
 \psi_t=2c_1\lambda_tA_{t+1},\quad
 \rho_t=\frac{q\,\vartheta_{t+1}\theta_{t+1}\phi_t}{\phi_{t+1}} .
\]
Then for all \(t\ge1\):
\begin{enumerate}
\item[(a)] \(2\lambda_tA_t=\theta_t(\phi_t-\varepsilon_t)\) and
\(\psi_t=1-\eta_t-r_t>0\); in particular \(0<r_t<1-\eta_t\) and
\(y_t<\frac N{N+1}\).
\item[(b)] \(\lambda_t=N\varepsilon_tg_t/(2\tau S)\) and
\(r_t^2=4\tau^2Sy_t/(N^2\gamma_t\phi_t^3)\).
\item[(c)] \(\displaystyle 4\kappa_t=\frac{(1+\eta_{t+1})(1-\eta_t-r_t)}{1-r_{t+1}}\),
\quad \(\displaystyle\frac{r_{t+1}}{1-r_{t+1}}=\frac{\rho_t\,r_t}{1-\eta_t-r_t}\),
\quad \(\displaystyle\frac{r_{t+1}^2}{r_t^2}=\frac{y_{t+1}}{y_t}\,
\frac{\vartheta_{t+1}}{\alpha^2}\,\frac{\phi_t^2}{\phi_{t+1}^3}\).
\end{enumerate}
\end{lemma}
\begin{proof}
(a) With \(\lambda_tz_t=y_t/N\) and \(\theta_t-\lambda_tz_t=\phi_t\), the
second equation of \eqref{jbs:eq:path} reads
\(\psi_t\phi_t=\phi_t-y_t/N-\varepsilon_t\), and the first, multiplied
by \(2\lambda_t\), becomes
\(2\lambda_tA_t=(\phi_t+y_t/N)(\phi_t-\varepsilon_t)\). Since
\(A_{t+1}\ge0\), \(\psi_t\ge0\), so \(r_t\le1-\eta_t<1\) and
\(\eta_t<1\). (b) The Bayes conditions give \(\lambda_t=b_tg_t/S\) and
\(b_t^2\gamma_t=Sy_t/\phi_t\). (c) By (a) at \(t+1\),
\(\psi_t=c_1(\lambda_t/\lambda_{t+1})\theta_{t+1}(\phi_{t+1}-\varepsilon_{t+1})\),
which is the first formula because \(\theta/\phi=1+\eta\). By (b),
\(g_{t+1}=\phi_{t+1}\gamma_{t+1}\) and
\(\alpha^2g_t=\vartheta_{t+1}\gamma_{t+1}\),
\(c_1\lambda_t/\lambda_{t+1}=q\vartheta_{t+1}\varepsilon_t/(\varepsilon_{t+1}\phi_{t+1})\).
Equating the two expressions for \(c_1\lambda_t/\lambda_{t+1}\) gives
\(\psi_tr_{t+1}=\rho_tr_t(1-r_{t+1})\). The right side is positive, so
\(\psi_t>0\), and this is the second formula. The third follows from (b)
and \(\gamma_t/\gamma_{t+1}=\vartheta_{t+1}/(\alpha^2\phi_t)\).
\end{proof}

So the transition system is a first-order recursion in
\((\gamma_t,y_t)\), and an equilibrium path is one of its orbits that
stays admissible for all time.

\subsubsection*{The gap certificate}

For \(N\ge1\), \(0<c\le1\) and \(0<y<\frac N{N+1}\) let
\[
 \mathcal L_c(y)=\frac{N\,(1-c\phi)\,(1-\eta)^2\,\bigl(N-c(N-1)\phi\bigr)^2}{\phi\,y},
 \qquad \phi=1-y,\quad \eta=\frac y{N\phi}.
\]

\begin{theorem}[gap certificate]\label{igr:thm:gap}
On a solution of \eqref{jbs:eq:path} the following are equivalent for
each \(t\ge1\):
\begin{enumerate}
\item[(G1)] \(g_{t+1}\ge c_1\,\theta_{t+1}\,\phi_t\,g_t\);
\item[(G2)] \(\rho_t\le1\);
\item[(G3)] \(z_{t+1}/\phi_{t+1}\le z_t/(\phi_t-y_t/N)\);
\item[(G4)] \(\mathcal L_{c}(y_t)\ge\alpha^2q\,c^2\) with
\(c=q\vartheta_{t+1}\).
\end{enumerate}
If they hold for all \(t\), then \(\mathcal Q(x)<0\) for every \(x\ne0\),
and the solution with the capacity condition is an equilibrium against
all orders and capacities. They hold at \(t\) whenever
\(1-y_{t+1}\ge q\,(1-y_t)\), in particular whenever the trade share does
not rise from \(t\) to \(t+1\).
\end{theorem}
\begin{proof}
\emph{The certificate.} Take \(\varpi_t=\theta_t\phi_t/2\) in
\eqref{igr:eq:super}. By Lemma~\ref{igr:lem:id},
\(c_1(\lambda_t/\lambda_{t+1})\varpi_{t+1}=\psi_t/(2(1-r_{t+1}))\), and
with \(\theta_t=\phi_t(1+\eta_t)\) the second condition of
\eqref{igr:eq:super} is \(\psi_t\le(1-\eta_t)(1-r_{t+1})\), that is
\(r_{t+1}(1-\eta_t)\le r_t\), which is (G3); the first condition then
holds because \((1-\eta_t)/2<1\). By the second formula of
Lemma~\ref{igr:lem:id}(c),
\(r_{t+1}(1-\eta_t-r_t)=\rho_tr_t(1-r_{t+1})\), so
\(r_{t+1}(1-\eta_t)\le r_t\) if and only if \(\rho_t\le1\). (G1) is (G2)
multiplied out with \(g_{t+1}=\phi_{t+1}\gamma_{t+1}\).

\emph{(G4).} Fix the state at \(t\) and write \(y=y_t\), \(r=r_t\),
\(\eta=\eta_t\), \(\phi=\phi_t\), \(\vartheta=\vartheta_{t+1}\). For
\(y'\in(0,1)\) put
\[
 \varsigma(y')=\sqrt{\frac{y'\vartheta}{y\,\alpha^2}}\,\frac{\phi}{(1-y')^{3/2}},
 \qquad
 \rho(y')=q\vartheta\phi\Bigl(1+\frac{y'}{N(1-y')}\Bigr),\qquad
 \Lambda(y')=(1-\eta-r)\frac{\varsigma(y')}{\rho(y')}+r\,\varsigma(y') .
\]
The last two formulas of Lemma~\ref{igr:lem:id}(c) say that
\(r_{t+1}=r\,\varsigma(y_{t+1})\) and \(\Lambda(y_{t+1})=1\). Both
\(\varsigma\) and
\(\varsigma/\rho=\sqrt{y'/(y\vartheta)}\,/\bigl(\alpha q\sqrt{1-y'}\,(1-y'(N-1)/N)\bigr)\)
increase strictly, so \(\Lambda\) and \(\rho\) increase strictly. Let
\(y_S\) be the point with \(\rho(y_S)=1\). Then \(\rho_t\le1\) if and
only if \(y_{t+1}\le y_S\), if and only if \(\Lambda(y_S)\ge1\), and
\(\Lambda(y_S)=(1-\eta)\varsigma(y_S)\): the cost term \(r\) has dropped
out. With \(c=q\vartheta\) one finds
\(1-y_S=c\phi/(N-(N-1)c\phi)\) and
\((1-\eta)^2\varsigma(y_S)^2=\mathcal L_c(y)/(\alpha^2qc^2)\).

\emph{Consequences.} Under (G3) for all \(t\),
Theorem~\ref{igr:thm:chain}(ii) gives \(\mathcal Q<0\), and
Proposition~\ref{jbs:prop:path}(n) gives the equilibrium. Since
\(\vartheta_{t+1}\le1\) and \(\theta_{t+1}\le1\),
\(\rho_t\le q\phi_t/\phi_{t+1}\).
\end{proof}

\begin{lemma}[the shape of the threshold]\label{igr:lem:L}
Let \(N\ge1\) and \(0<c\le1\).
\begin{enumerate}
\item[(i)] On the set where \(\mathcal L_c(y)<c^2\) the function
\(\mathcal L_c\) is strictly decreasing. Hence for every
\(\varkappa\le c^2\) the set \(\{\mathcal L_c<\varkappa\}\) is an interval
\((y^*,\frac N{N+1})\).
\item[(ii)] \(\mathcal L_c(y)/c^2\) is decreasing in \(c\).
\item[(iii)] If \(N\ge2\) and \(y\le(N-\sqrt N)/(N+1-\sqrt N)\), then
\(\mathcal L_c(y)\ge c\). If \(N=1\) and
\(y\le\min\{\tfrac15,\tfrac12\sqrt{1-q}\}\), then
\(\mathcal L_q(y)\ge q^3\).
\end{enumerate}
\end{lemma}
\begin{proof}
Write \(\mathcal L_c=N\,a_1a_2a_3\) with \(a_1=(1-c\phi)/y\),
\(a_2=(1-\eta)^2\), \(a_3=B^2/\phi\) and \(B=N-c(N-1)\phi\ge1\). Then
\(a_1\ge c\), because \(1-c\phi-cy=1-c\), and \(a_3\ge1\). The logarithmic
derivatives in \(y\) are
\[
 -\frac{1-c}{y(1-c\phi)}\le0,\qquad -\frac{2}{N\phi^2(1-\eta)},\qquad
 \frac{2c(N-1)}B+\frac1\phi .
\]
(i) If \(\mathcal L_c<c^2\), then \(Nc(1-\eta)^2B^2/\phi<c^2\), so
\(1/(1-\eta)>B\sqrt{N/\phi}\) and \(\eta>1-1/\sqrt N\), which gives
\(\phi<1/w\) with \(w=N+1-\sqrt N\). The sum of the three derivatives is
negative if \(2(N-1)\phi+1<2/(\sqrt N\phi^{3/2})\), and this follows from
\(2(N-1)/w+1<2w^{3/2}/\sqrt N\). The left side is at most \(3.4\) because
\(5(N-1)\le6w\) for all \(N\); the right side is \(2\), \(2.82\), \(3.94\)
for \(N=1,2,3\), where the left side is \(1\), \(2.27\), \(2.77\), and it
is at least \(3\sqrt2\) for \(N\ge4\), where \(w\ge3\) and \(w\ge N/2\). An
interval on which a continuous function stays below \(\varkappa\) and
decreases cannot end before \(\frac N{N+1}\). (ii) \((1-c\phi)/c^2\) and
\(B\) decrease in \(c\). (iii) For \(N\ge2\),
\(\mathcal L_c\ge Nc(1-\eta)^2\ge c\) when \(\eta\le1-1/\sqrt N\). For
\(N=1\), \(\mathcal L_q(y)=(1-q\phi)(1-2y)^2/(\phi^3y)\), and with
\((1-2y)^2=\phi^3-y+y^2+y^3\ge\phi^3-y\),
\[
 (1-q\phi)(1-2y)^2-q^3\phi^3y\ \ge\ (1-q)(\phi^3-y)-qy^2
 \ \ge\ \tfrac14(1-q)-y^2
\]
for \(y\le\tfrac15\), where \(\phi^3-y\ge0.312\).
\end{proof}

\begin{theorem}[the lot corner]\label{igr:thm:lot}
Let \(\iota=0\), that is \(\Sigma=0\) and \(s=0\), with \(a\ge0\),
\(q<1\) and \(N\ge1\). Every solution of \eqref{jbs:eq:path} in the sense
of Proposition~\ref{jbs:prop:path} satisfies (G1) for all \(t\). Hence
every such solution that satisfies the capacity condition is an
equilibrium against all orders and capacities, at every capacity rent
\(k\), every number of insiders, every batch length and every prior
variance.
\end{theorem}
\begin{proof}
Here \(\gamma_{t+1}=\alpha^2g_t\), so \(\vartheta_{t+1}=1\) and \(c=q\) in
(G4) for every \(t\). Suppose (G2) fails at \(t\). By the proof of
Theorem~\ref{igr:thm:gap}, \(y_{t+1}>y_S(y_t)\) and
\(\mathcal L_q(y_t)<\alpha^2q^3\le q^2\), where
\[
 y_S(y)=\frac{N(1-q\phi)}{N-(N-1)q\phi}\ \ge\
 \frac{Ny}{1+(N-1)y}\ \ge\ y,
\]
because the middle expression decreases in \(q\phi\). So
\(y_{t+1}>y_t\), and by Lemma~\ref{igr:lem:L}(i)
\(\mathcal L_q(y_{t+1})<\alpha^2q^3\): (G2) fails at \(t+1\). By induction
\(y_s\) increases for \(s\ge t\) and \(y_{s+1}>y_S(y_s)\). The sequence
is bounded by \(\frac N{N+1}\) (Lemma~\ref{igr:lem:id}(a)), so it
converges to some \(\bar y\in(0,\frac N{N+1}]\) with
\(\bar y\ge y_S(\bar y)\). But \(y_S(\bar y)>\bar y\): for \(N\ge2\)
because \(N\bar y/(1+(N-1)\bar y)>\bar y\) when \(\bar y<1\), and for
\(N=1\) because \(y_S(\bar y)=1-q+q\bar y\) and \(q<1\). This is a
contradiction.
\end{proof}

\begin{proposition}[a moving fundamental: sufficient conditions in
primitives]\label{igr:prop:prim}
Let \(a>0\), \(\iota>0\) and \(\gamma_{\max}=\max(g_0,\Sigma/(2a)-s)\). On every
solution \(y_t\le N^2\gamma_{\max}T^2\Delta/\sigma^2\) for all \(t\).
Hence a solution is an equilibrium against all orders and capacities if
its capacity per insider satisfies
\[
 T\ \le\ \frac{\sigma}{N}\sqrt{\frac{y^\circ}{\gamma_{\max}\Delta}},\qquad
 y^\circ=\begin{cases}
 \dfrac{N-\sqrt N}{N+1-\sqrt N},& N\ge2,\\[2ex]
 \min\bigl\{\tfrac15,\tfrac12\sqrt{1-q}\bigr\},& N=1.
 \end{cases}
\]
For \(N\ge2\) the bound does not depend on the deadline rate, and for
\(N=1\) it is of order \(\sigma\,(\nu/\Delta)^{1/4}/\sqrt{\gamma_{\max}}\)
as \(\Delta\to0\), so for frequent batches it covers every bounded
capacity.
\end{proposition}
\begin{proof}
By Lemma~\ref{igr:lem:id}(a), \(\varepsilon_t<\phi_t\le1\), so
\(z_t<1/(2\tau)\), and
\(y_t=b_t^2\gamma_t/(b_t^2\gamma_t+S)\le N^2z_t^2\gamma_t/S\) with
\(\gamma_t\le\gamma_{\max}\), \(\tau=1/(2T\Delta)\) and
\(S=\sigma^2\Delta\). If \(y_t\le y^\circ\), then by
Lemma~\ref{igr:lem:L}(ii) and (iii), with
\(c=q\vartheta_{t+1}\le q\),
\(\mathcal L_c(y_t)\ge c^2\mathcal L_q(y_t)/q^2\ge\alpha^2qc^2\), which is
(G4); for \(N\ge2\) one may use \(\mathcal L_c\ge c\ge c^2\) directly.
\end{proof}

For \(N\ge2\) the capacity condition of this proposition is not needed
for the conclusion: every solution is an equilibrium against all orders
and capacities, at every capacity (Theorem~\ref{mru:thm:N2}). The
proposition remains the statement about the gap certificate itself, and
for \(N=1\) its threshold \(y^\circ\) is improved to \(y^\sharp\) in
Corollary~\ref{mru:cor:N1}.

\begin{remark}[frequent batches]\label{igr:rem:cont}
In the formal limit \(\Delta\to0\) with capacity \(T\) fixed, the system
becomes \(\beta=NT(1-\psi)\), \(\lambda=\beta\gamma/\sigma^2\),
\(\psi=2A\lambda\),
\[
 \dot\gamma=-2a\gamma+\iota_c-\lambda\beta\gamma,\qquad
 \dot A=\bigl(\nu+2a+2\tfrac{N-1}N\lambda\beta\bigr)A-\tfrac T2(1-\psi)^2 ,
\]
with \(\iota_c\) the rate of \(\iota\), and the condition
\(\kappa_t\le\frac14\) becomes
\(\dot\lambda/\lambda\ge-(\nu+2a+2\frac{N-1}N\lambda\beta)\). On every
solution
\[
 \frac{\dot\lambda}{\lambda}+\nu+2a+2\tfrac{N-1}N\lambda\beta
 =(1-\psi)\Bigl[\nu+\frac{\iota_c}{\gamma}+\tfrac{N-1}N\lambda\beta\Bigr]>0 ,
\]
and (G1) becomes
\(\dot g/g+\nu+2a+\frac{2N-1}N\lambda\beta=\nu+\iota_c/g+\frac{N-1}N\lambda\beta>0\),
which is the law of motion of the gap. So in continuous time there is no
profitable round trip on any solution, for any primitives. The margin of
\eqref{jbs:eq:cert} and of \(\kappa_t\le\frac14\) carries the factor
\(1-\psi\), which tends to zero as the capacity rent vanishes (the Kyle
limit, in which \(\lambda_te^{\nu t}\) is constant for one insider and
the insider is indifferent to round trips). This is why the margin of
\eqref{jbs:eq:cert} in Numerical result~\ref{jbs:num:lot} shrinks like
\(\Delta^2\), while the margin of (G1) is of first order in \(\Delta\).
The limit is formal: convergence of the batch solutions is not proved
here.
\end{remark}

\begin{numresult}[the tests on computed paths]\label{igr:num:rt}
(a) Lot corner, \(\Sigma_0=\sigma=\nu=1\), \(N=1\), \(k=10^{-8}\). At
\(\Delta=0.08\), \(0.04\), \(0.02\), \(0.01\), \(0.005\), \(0.0025\) the
margin of \eqref{jbs:eq:cert} is \(-0.01759\), \(-0.00520\), \(-0.00143\),
\(-0.00038\), \(-0.00010\), \(-0.00002\); the largest value of
\(c_1\theta_{t+1}\phi_tg_t/g_{t+1}-1\) is \(-0.07689\), \(-0.03921\),
\(-0.01980\), \(-0.00995\), \(-0.00499\), \(-0.00250\); and the smallest
\(h_t\) of Theorem~\ref{igr:thm:chain} is \(0.566\), \(0.536\), \(0.519\),
\(0.510\), \(0.505\), \(0.503\). So the path at \(\Delta=0.005\), which
Numerical result~\ref{jbs:num:lot} left unevaluated, is an equilibrium,
as Theorem~\ref{igr:thm:lot} says it must be; its survival-weighted error
is \(0.33614\), and at \(\Delta=0.0025\) it is \(0.33480\). (b) On the nine
paths of Table~\ref{jbs:tab:lot}, the six paths of
Numerical result~\ref{ji:num:cert} and five paths with \(N=3\),
\(s=0.75\) and rent \(0.05\), \(0.2\), \(0.5\), \(0.8\), \(0.95\) times
\(\bar\gamma^0/2\), the margin of (G1) lies between \(-0.513\) and
\(-0.039\) and the smallest \(h_t\) between \(0.548\) and \(0.844\). The
identities of Lemma~\ref{igr:lem:id}(c) hold to \(3\cdot10^{-11}\) on all
paths. (c) In 958 random economies with prescribed capacity (batch length
from \(0.02\) to \(3\), deadline rate from \(0.01\) to \(3\), one to six
insiders, prior gap up to \(e^{12}\) times its long-run value, lot corner
and moving fundamental), \eqref{jbs:eq:cert} fails on 72 paths, with
margin up to \(+0.54\), while \(\kappa_t\le\frac14\), (G1) and the exact
test hold on all: the largest value of \(4\kappa_t-1\) is
\(-6\cdot10^{-6}\), the largest margin of (G1) is \(-6.6\cdot10^{-4}\) and
the smallest \(h_t\) is \(0.501\). (d) The recursion for \(h_t\) agrees
in sign with the largest eigenvalue of the truncated form on 400
synthetic coefficient sequences, and the equivalence of (G2) and (G4) on
4000 random one-step states, of which 84 violate both.
\end{numresult}

\begin{remark}[scope]\label{igr:rem:scope}
For independent signals, the hierarchy is a computation with an exact
error measure and not a convergence theorem: that \(\varepsilon_K\to0\)
is observed, in 34 economies, and not proved, and optimality of the
precision against large deviations is checked on a grid of thirteen
precisions with the capacity optimised again. Uniqueness of the
equilibrium is not addressed. For the transition path,
Theorem~\ref{igr:thm:lot} settles the lot corner, and
Proposition~\ref{igr:prop:prim} a capacity range for a moving
fundamental. The step of the lot proof that fails when \(\iota>0\) is
persistence: after a violation the gap falls, \(\vartheta_{t+2}\) falls
with it, and the threshold in (G4) moves in the favourable direction, so
a single violation is not excluded by that argument. No violation was
found on the paths of Numerical result~\ref{igr:num:rt}; a one-insider
solution that violates (G1) at small capacity rent is computed in
Numerical result~\ref{mru:num:G1}, so for a moving fundamental the gap
certificate is not a route to a theorem without a capacity condition.
Uniqueness of the solution and the club's choice of report quality
along the transition remain open. The inequality
\(\kappa_t\le\frac14\) held on all computed paths with a margin that can
be as small as \(10^{-5}\); it is proved for two or more insiders on
every solution (Theorem~\ref{mru:thm:N2}) and for one insider in the
ranges of Corollary~\ref{mru:cor:N1}. The programs and their stored output (353 checks) are distributed with
this edition in
\nolinkurl{verification/generators/v390_indep_generic_rt}.
\end{remark}
\par\endgroup

% ===== module mru: round trips on the transition path with a moving fundamental (follows module igr) =====
\begingroup\sloppy
\providecommand{\av}{}\renewcommand{\av}[1]{\langle #1\rangle}
\section[Round trips with a moving fundamental]{Round trips on a transition path with a moving fundamental: the scalar bound, the failure of the gap certificate, and uniqueness}\label{mru:sec}

A solved transition path is an equilibrium only if no insider can profit from a round trip:
pushing the price while the price coefficient is high and unwinding after it has fallen.
For the lot corner this was excluded on every solution by the gap certificate (G1) of
Theorem~\ref{igr:thm:gap}. For a moving fundamental the same certificate was available only below a
capacity threshold (Proposition~\ref{igr:prop:prim}), and the stronger-looking scalar bound
\(\kappa_t\le\frac14\) was observed and not proved. This section settles the relation
between the two tests and most of the question. The scalar bound is not the stronger test:
it is implied by (G1) batch by batch, and it survives where (G1) does not. With two or more
insiders it holds on every solution, for all primitives, by a three-line argument, so the
capacity threshold disappears. With one insider (G1) is false on solutions with a moving
fundamental when the capacity rent is small; the scalar bound still holds on all computed
paths, it is proved in an explicit range, and the general case is reduced to one statement
about three consecutive batches.

Round trips under time-varying price impact are a known source of price manipulation
\citep{hubermanstanzl2004,gatheral2010,alfonsischiedslynko2012,fruthschonebornurusov2014,alfonsiacevedo2014}.
In that literature the impact function, or the depth and resilience of the book, is given:
\citet{fruthschonebornurusov2014} characterise when time-dependent liquidity admits
profitable round trips, and \citet{alfonsiacevedo2014} do so for general book shapes. Here
the coefficient is the equilibrium price coefficient of a solved transition path, and the
question is whether that path itself excludes them. In equilibrium with stochastic
liquidity the comparison is \citet{collindufresnefos2016}. The discrete-time existence
result for several insiders of \citet{choilarsen2026} has a constant fundamental and fixed
dates and does not cover a moving fundamental with rented capacity. The test of positive
definiteness of a tridiagonal form by the signs of its pivots, used through
Theorem~\ref{igr:thm:chain}, is textbook linear algebra; what is claimed here is the bound
on the pivots along every solution. The literature search behind these sentences was
targeted and read the two nearest papers at the level of their abstracts; it is not a
proof of novelty.

\subsection{Setting}\label{mru:sec:setting}

Notation is that of the transition system \eqref{jbs:eq:path} and of Lemma~\ref{igr:lem:id}:
\(N\ge1\) insiders, \(a\ge0\), \(\alpha=e^{-a\Delta}\le1\), \(q=e^{-\nu\Delta}<1\), \(c_1=q\alpha^2\),
\(S=\sigma^2\Delta\), \(\iota\ge0\), \(\gamma_t=\alpha^2g_{t-1}+\iota\), \(\phi_t=g_t/\gamma_t\),
\(y_t=1-\phi_t\), \(z_t=b_t/N\), \(\theta_t=1-y_t(N-1)/N\), \(\tau=1/(2T\Delta)\), and
\begin{gather*}
 \eta_t=\frac{y_t}{N\phi_t},\qquad u_t=1+\eta_t=\frac{\theta_t}{\phi_t},\qquad
 \varepsilon_t=2\tau z_t,\qquad r_t=\frac{\varepsilon_t}{\phi_t},\\
 \psi_t=1-\eta_t-r_t,\qquad
 \vartheta_{t+1}=\frac{\alpha^2g_t}{\gamma_{t+1}},\qquad
 \rho_t=q\,\vartheta_{t+1}\,\phi_t\,u_{t+1}.
\end{gather*}
A \emph{solution} is a solution of the transition system in the sense of
Proposition~\ref{jbs:prop:path}: \(A_t\ge0\) bounded and \(\upsilon_t>0\). Unless the
contrary is said, \(\tau>0\), so that \(r_t>0\). At \(\tau=0\) (unbounded capacity)
\(r_t=0\) for all \(t\); the statements below that divide by \(r_t\) or \(z_t\), or assert
a strict inequality between \(r_{t+1}\) and \(r_t\), are then void or hold with equality,
and Theorem~\ref{mru:thm:N2} holds unchanged, since its proof uses only
Lemma~\ref{mru:lem:forms}(a), (b) and Lemma~\ref{mru:lem:viol}(i), (ii). By Lemma~\ref{igr:lem:id}, on a solution
\(\psi_t>0\), hence \(\eta_t<1\) and \(r_t<1-\eta_t\), for every \(t\). Write
\[
 K_t=4\kappa_t=\frac{c_1\theta_{t+1}^2\lambda_t}{\lambda_{t+1}},\qquad
 \Psi_t=1-\psi_t=\eta_t+r_t\in(0,1).
\]
By Theorem~\ref{igr:thm:chain}(ii), \(K_t\le1\) for all \(t\) implies \(\mathcal Q(x)<0\) for every
\(x\ne0\), and then a solution with the capacity condition is an equilibrium against all
orders and capacities. The gap certificate (G1) at \(t\) is \(\rho_t\le1\)
(Theorem~\ref{igr:thm:gap}, form (G2)).

\subsection{The scalar bound in four forms}

\begin{lemma}[forms of \(K_t\)]\label{mru:lem:forms}
On a solution, for every \(t\ge1\):
\begin{enumerate}
\item[(a)] \(\displaystyle K_t=\frac{u_{t+1}\psi_t}{1-r_{t+1}}=u_{t+1}\bigl(\psi_t+\rho_tr_t\bigr)\),
and therefore
\begin{equation}\label{mru:eq:one}
 1-K_t=u_{t+1}\bigl[\eta_t+r_t(1-\rho_t)\bigr]-\eta_{t+1}.
\end{equation}
\item[(b)] \(\displaystyle K_t^2=\alpha^2q^2\,\vartheta_{t+1}\,\theta_{t+1}^4\,
\frac{y_t}{y_{t+1}\phi_{t+1}}
=\alpha^2q\,\rho_t\,\theta_{t+1}^2\,\frac{u_{t+1}\eta_t}{\eta_{t+1}}\).
\item[(c)] With \(K^0_t=u_{t+1}(1-\eta_t)\) and \(\mathsf t_t=r_t/(1-\eta_t)\in(0,1)\),
\(K_t=K^0_t\bigl(1-\mathsf t_t+\mathsf t_t\rho_t\bigr)\): the number \(K_t\) is a convex
combination of its value without a capacity cost and \(\rho_t\) times that value.
\item[(d)] The following are equivalent: \(K_t\le1\);
\(\Psi_{t+1}\le u_{t+1}\Psi_t\);
\(z_{t+1}\phi_{t+1}\ge q\,\vartheta_{t+1}\theta_{t+1}^2z_t\);
\(y_{t+1}\phi_{t+1}/\theta_{t+1}^4\ge\alpha^2q^2\vartheta_{t+1}y_t\).
\end{enumerate}
\end{lemma}
\begin{proof}
(a) The first expression is Lemma~\ref{igr:lem:id}(c). The second formula there,
\(r_{t+1}/(1-r_{t+1})=\rho_tr_t/\psi_t\), gives \(1-r_{t+1}=\psi_t/(\psi_t+\rho_tr_t)\).
Then \(K_t=u_{t+1}(1-\eta_t)-u_{t+1}r_t(1-\rho_t)\), and
\(1-u_{t+1}(1-\eta_t)=u_{t+1}\eta_t-\eta_{t+1}\).
(b) By the Bayes conditions \(\lambda_t^2=y_t\phi_t\gamma_t/S\), and
\(\gamma_t/\gamma_{t+1}=\vartheta_{t+1}/(\alpha^2\phi_t)\), so
\(\lambda_t^2/\lambda_{t+1}^2=y_t\vartheta_{t+1}/(\alpha^2y_{t+1}\phi_{t+1})\); this is the
first form. For the second, \(y=N\eta\phi\) and \(\theta=\phi u\) give
\(\theta_{t+1}^4y_t/(y_{t+1}\phi_{t+1})=\theta_{t+1}^2u_{t+1}^2\,\eta_t\phi_t/\eta_{t+1}\).
(c) is (a) rewritten. (d) By (a), \(K_t\le1\) reads \(u_{t+1}(1-\Psi_t)\le u_{t+1}-\Psi_{t+1}\).
By (a) and \(r=\varepsilon/\phi\), \(K_t=u_{t+1}\rho_tr_t/r_{t+1}
=q\vartheta_{t+1}\theta_{t+1}^2z_t/(\phi_{t+1}z_{t+1})\). The last form is (b).
\end{proof}

In the form \(\Psi_{t+1}\le u_{t+1}\Psi_t\) the bound says that the share
\(\Psi_t=1-2c_1\lambda_tA_{t+1}\) of the gap that an insider does not leave for later may
grow from one batch to the next by at most the factor \(1+\eta_{t+1}\).

\begin{lemma}[what a violation forces]\label{mru:lem:viol}
Let \(K_t>1\) on a solution. Then
\begin{enumerate}
\item[(i)] \(\rho_t>1\): the gap certificate fails at \(t\);
\item[(ii)] \(y_{t+1}>y_t\), and more precisely \(\eta_{t+1}>N\eta_t\);
\item[(iii)] \(\phi_{t+1}<\alpha^2q^2\,\vartheta_{t+1}\,\theta_{t+1}^4\), in particular
\(y_{t+1}>1-\alpha^2q^2\);
\item[(iv)] \(r_{t+1}>r_t\) if \(\tau>0\).
\end{enumerate}
\end{lemma}
\begin{proof}
(i) Suppose \(\rho_t\le1\). By \eqref{mru:eq:one} and \(K_t>1\),
\(\eta_{t+1}>u_{t+1}\eta_t+u_{t+1}r_t(1-\rho_t)\ge u_{t+1}\eta_t\). Then
Lemma~\ref{mru:lem:forms}(b) gives
\(K_t^2<\alpha^2q\,\rho_t\,\theta_{t+1}^2\le\alpha^2q<1\), a contradiction; here
\(\alpha^2\le1\) because \(a\ge0\).
(ii) By (i), \(u_{t+1}>1/(q\vartheta_{t+1}\phi_t)\ge1/\phi_t=1+N\eta_t\).
(iii) Lemma~\ref{mru:lem:forms}(b) with \(K_t>1\) and \(y_t<y_{t+1}\).
(iv) \(r_{t+1}/(1-r_{t+1})=\rho_tr_t/\psi_t>r_t/\psi_t>r_t/(1-r_t)\), because
\(\psi_t<1-r_t\).
\end{proof}

\begin{corollary}[the scalar bound is the weaker certificate]\label{mru:cor:weaker}
On a solution, (G1) at \(t\) implies \(\kappa_t\le\frac14\) at \(t\). In particular
\(\kappa_t\le\frac14\) for all \(t\) on every solution in the lot corner
(Theorem~\ref{igr:thm:lot}), and whenever \(1-y_{t+1}\ge q(1-y_t)\).
\end{corollary}

So the two sufficient conditions of Theorem~\ref{igr:thm:chain}(ii) and Theorem~\ref{igr:thm:gap} are ordered, and
the order is the reverse of what the margins on computed lot paths suggest: there the
margin of (G1) is of first order in \(\Delta\) and that of \(K_t\le1\) of second order, yet
the set of paths on which \(K_t\le1\) holds is the larger one.

\subsection{Two or more insiders}

\begin{theorem}[the scalar bound for \(N\ge2\)]\label{mru:thm:N2}
Let \(N\ge2\), \(q<1\), \(\iota\ge0\) and \(a\ge0\). On every solution of the transition
system \(\kappa_t\le\frac14\) for all \(t\ge1\). Hence \(\mathcal Q(x)<0\) for every
\(x\ne0\), and every solution that satisfies the capacity condition is an equilibrium
against all orders and capacities: at every capacity rent, every prior gap \(g_0\), every
batch length, every deadline rate and every report quality.
\end{theorem}
\begin{proof}
Suppose \(K_t>1\). By Lemma~\ref{mru:lem:viol}(i) and (ii), \(\rho_t>1\) and
\(\eta_t/\eta_{t+1}<1/N\). By Lemma~\ref{mru:lem:forms}(b), with
\(\rho_t=q\vartheta_{t+1}\phi_tu_{t+1}\le u_{t+1}\),
\[
 1<K_t^2=\alpha^2q\,\rho_t\,\theta_{t+1}^2\,\frac{u_{t+1}\eta_t}{\eta_{t+1}}
 <\frac{\theta_{t+1}^2u_{t+1}^2}{N}
 =\frac{(1+\eta_{t+1})^4}{N\,(1+N\eta_{t+1})^2},
\]
because \(\theta=u\phi=(1+\eta)/(1+N\eta)\). So
\(\sqrt N\,(1+Nx)<(1+x)^2\) at \(x=\eta_{t+1}\). The function
\(x\mapsto\sqrt N(1+Nx)-(1+x)^2\) is concave, equals \(\sqrt N-1>0\) at \(x=0\) and
\(\sqrt N(1+N)-4>0\) at \(x=1\) for \(N\ge2\), so it is positive on \([0,1]\). Hence
\(\eta_{t+1}>1\), which contradicts \(\psi_{t+1}>0\). The consequences are
Theorem~\ref{igr:thm:chain}(ii) and part (n) of Proposition~\ref{jbs:prop:path}.
\end{proof}

The argument uses one fact about the next batch, \(\eta_{t+1}<1\), which is the positivity
of the continuation value. With several insiders a fall of the price coefficient by more
than the factor \(c_1\theta_{t+1}^2\) would need a trade share at \(t+1\) that no symmetric
profile can have. For one insider the same computation ends with \(2(1+x)>(1+x)^2\), which
is true, and no contradiction arises in one step.

\begin{corollary}[existence of the unseasoned equilibrium, \(N\ge2\)]\label{mru:cor:exist}
Let \(N\ge2\), \(a,\Sigma,\nu,\sigma>0\) and \(s\in(0,\Sigma/2a)\). An equilibrium of the
batch economy with prior gap \(g_0\), report quality \(s\) and capacity rent \(k\), symmetric,
linear and Markov, exists if and only if \(\bar\gamma^0>2k\), where \(\bar\gamma^0\) is the
survival-weighted no-trade gap. Every solution of the transition system with the capacity
condition is such an equilibrium, and the rent per insider is positive.
\end{corollary}
\begin{proof}
Theorem~\ref{ji:thm:exist}(ii) gives a bounded solution with the capacity condition
if and only if \(\bar\gamma^0>2k\); Theorem~\ref{mru:thm:N2} makes every solution an
equilibrium. Positivity of the rent is the last step of the proof of
Corollary~\ref{ji:cor:all}, which uses only \(\mathcal Q(x)<0\).
\end{proof}

This removes the threshold \(k_*\) of Corollary~\ref{ji:cor:all} and the capacity cap
\(T\le(\sigma/N)\sqrt{y^\circ/(\gamma_{\max}\Delta)}\) of Proposition~\ref{igr:prop:prim} for
\(N\ge2\): with two or more insiders the transition path with a moving fundamental is an
equilibrium at every capacity. What the corollary does not give is uniqueness of the
solution, and it takes the report quality \(s\) as fixed along the path.

\subsection{One insider}

Let \(N=1\), so \(\theta_t=1\), \(u_t=1/\phi_t\), \(y_t<\frac12\) on a solution, and put
\(e=\alpha^2q\) and \(P_t=q\vartheta_{t+1}\le q\).

\begin{proposition}[where a violation can sit]\label{mru:prop:N1}
Let \(N=1\) and \(K_t>1\) on a solution. Then:
\begin{enumerate}
\item[(i)] \(P_t>\phi_{t+1}(e+y_{t+1})/e\) and \(y_{t+1}>1-eP_t\ge1-\alpha^2q^2\);
\item[(ii)] \(\phi_{t+1}^2<P_t(1-2y_t)\);
\item[(iii)] \(\displaystyle 1-2y_t<\frac{e^2P_t}{\bigl(1+\sqrt{1-(2-e)eP_t}\bigr)^2}\);
\item[(iv)] if \(e\ge1/\sqrt2\), then \(y_{t+1}<b^*(e)\), the smaller root of
\[
 g_e(b)=-(4e^3+1)\,b^2+(4e^3+e^2-e+1)\,b-e^2,\qquad
 b^*(1)=\tfrac{5-\sqrt5}{10}=0.2764\ldots
\]
\end{enumerate}
\end{proposition}
\begin{proof}
(i) By Lemma~\ref{mru:lem:forms}(b), \(K_t>1\) reads \(y_{t+1}\phi_{t+1}<eP_ty_t\), that is
\(P_t>y_{t+1}\phi_{t+1}/(ey_t)\), and \(\rho_t>1\) reads \(P_t>\phi_{t+1}/\phi_t\). The
first bound decreases in \(y_t\), the second increases, and they agree at
\(y_t=y_{t+1}/(e+y_{t+1})\), where both equal \(\phi_{t+1}(e+y_{t+1})/e\). The second
statement is Lemma~\ref{mru:lem:viol}(iii).
(ii) By Lemma~\ref{mru:lem:forms}(c) and \(\rho_t>1\), \(1<K_t<K^0_t\rho_t
=P_t(1-2y_t)/\phi_{t+1}^2\).
(iii) Put \(\mathsf s=\sqrt{P_t(1-2y_t)}\). By (ii), \(y_{t+1}>1-\mathsf s\), and
\(y_{t+1}<\frac12\). The map \(y\mapsto y(1-y)\) increases on \((0,\frac12)\), so
\((1-\mathsf s)\mathsf s<y_{t+1}\phi_{t+1}<eP_ty_t=e(P_t-\mathsf s^2)/2\), that is
\((2-e)\mathsf s^2-2\mathsf s+eP_t>0\). The roots are
\(\mathsf s_\pm=(1\pm\sqrt{1-(2-e)eP_t})/(2-e)\). Since
\((2-e)\sqrt{P_t}-1\le\sqrt{1-(2-e)eP_t}\) (square it: \(2P_t\le2\sqrt{P_t}\)),
\(\mathsf s<\sqrt{P_t}\le\mathsf s_+\). So \(\mathsf s<\mathsf s_-=eP_t/(1+\sqrt{1-(2-e)eP_t})\).
(iv) Since \(\iota=\gamma_{t+1}(1-\vartheta_{t+1})\),
\(\vartheta_{t+2}=\alpha^2\phi_{t+1}/(\alpha^2\phi_{t+1}+1-\vartheta_{t+1})\), and with
\(\alpha^2=e/q\), \(P_{t+1}=eq\phi_{t+1}/(e\phi_{t+1}+q-P_t)\). Its derivative in
\(q\) has the sign of \(e\phi_{t+1}-P_t<0\), and it increases in \(P_t\); with (i),
\[
 P_{t+1}>\frac{e\phi_{t+1}}{e\phi_{t+1}+1-P_t}
 >\frac{e^2\phi_{t+1}}{e^2\phi_{t+1}+y_{t+1}(e-\phi_{t+1})} .
\]
By Lemma~\ref{mru:lem:forms}(b) at \(t+1\) and \(y(1-y)\le\frac14\),
\(K_{t+1}\ge2\sqrt{eP_{t+1}y_{t+1}}\), and \(eP_{t+1}y_{t+1}\ge\frac14\) follows from the
last display when \(g_e(y_{t+1})\ge0\). The quadratic \(g_e\) is concave with
\(g_e(0)<0\) and \(g_e(\frac12)=(2e-1)(2e^2-1)/4\ge0\), so \(g_e\ge0\) on
\([b^*(e),\frac12]\). Suppose \(y_{t+1}\ge b^*(e)\). Then \(K_{t+1}>1\), by
Lemma~\ref{mru:lem:viol}(ii) \(y_{t+2}>y_{t+1}\ge b^*(e)\), and by induction \(K_s>1\) and
\(y_s\) increases for all \(s\ge t\). By Lemma~\ref{mru:lem:forms}(d),
\(\Psi_{s+1}>u_{s+1}\Psi_s\ge u_{t+1}\Psi_s\), so \(\Psi_s\) grows geometrically. This
contradicts \(\Psi_s<1\).
\end{proof}

\begin{corollary}[one insider: proved ranges]\label{mru:cor:N1}
Let \(N=1\). On a solution \(\kappa_t\le\frac14\) at \(t\) in each of the following cases.
\begin{enumerate}
\item[(a)] \(\alpha^2q^2\le\frac12\), that is \((a+\nu)\Delta\ge\frac12\ln2\): then for
all \(t\), on every solution, at every capacity rent.
\item[(b)] \(y_{t+1}\le1-\alpha^2q^2\vartheta_{t+1}\), or \(y_{t+1}\ge b^*(\alpha^2q)\) when
\(\alpha^2q\ge1/\sqrt2\).
\item[(c)] \(y_t\le y^\sharp\), where
\[
 y^\sharp=\frac12\Bigl[1-\frac{e^2q}{\bigl(1+\sqrt{1-(2-e)eq}\bigr)^2}\Bigr],\qquad e=\alpha^2q .
\]
\end{enumerate}
Consequently a one-insider solution with a moving fundamental is an equilibrium against
all orders and capacities if \(T\le\sigma\sqrt{y^\sharp/(\gamma_{\max}\Delta)}\), with
\(\gamma_{\max}=\max(g_0,\Sigma/(2a)-s)\). As \(\Delta\to0\),
\(y^\sharp=\sqrt{\nu\Delta}\,(1+o(1))\).
\end{corollary}
\begin{proof}
(a) By Proposition~\ref{mru:prop:N1}(i) a violation needs \(y_{t+1}>1-\alpha^2q^2\ge\frac12\).
(b) is (i) and (iv). (c) The right side of (iii) increases in \(P_t\le q\). The capacity
statement uses \(y_t\le\gamma_{\max}T^2\Delta/\sigma^2\) from the proof of
Proposition~\ref{igr:prop:prim}, and \(1-(2-e)eq=\nu\Delta\,(1+o(1))\).
\end{proof}

Proposition~\ref{igr:prop:prim} has \(y^\circ=\min\{\frac15,\frac12\sqrt{1-q}\}\) in the place of
\(y^\sharp\). The new threshold has no absolute cap, it is twice the old one for frequent
batches, and it tends to \(\frac12\), which no solution exceeds, as \(\alpha^2q^2\)
decreases to \(\frac12\). A cap remains for one insider with frequent batches.

\begin{proposition}[reduction for one insider]\label{mru:prop:red}
Let \(N=1\). Suppose that for any three consecutive states of the forward recursion with
\(\psi_t>0\) and \(\psi_{t+1}>0\),
\begin{equation}\label{mru:eq:P}\tag{P}
 K_t>1\quad\Longrightarrow\quad K_{t+1}>1 .
\end{equation}
Then \(\kappa_t\le\frac14\) for all \(t\) on every solution, for all primitives. Property
\eqref{mru:eq:P} holds whenever \(g_e(y_{t+1})\ge0\).
\end{proposition}
\begin{proof}
Under \eqref{mru:eq:P} a violation at \(t\) gives \(K_s>1\) for all \(s\ge t\), and the last
four lines of the proof of Proposition~\ref{mru:prop:N1}(iv) apply. The second statement is
the first half of that proof.
\end{proof}

In the threshold form of Theorem~\ref{igr:thm:gap}, \eqref{mru:eq:P} is the following inequality. Let
\(y_1\) be the smaller root of \(y_1(1-y_1)=eP_{t+1}y_{t+1}\) when
\(eP_{t+1}y_{t+1}<\frac14\). Then \(K_{t+1}>1\) if and only if
\[
 y_1-\eta_{t+1}+r_{t+1}\Bigl(\frac{P_{t+1}\phi_{t+1}}{1-y_1}-1\Bigr)>0 ,
\]
provided \(y_{t+2}<\frac12\), which holds on a solution because \(\psi_{t+2}>0\) but
does not follow from \(\psi_{t+1}>0\) alone. The open case is \(1-eP_t<y_{t+1}<b^*(e)\). The margin is of the order of \(K_t-1\),
so the exact value of \(K_t\) cannot be discarded in a proof.

\begin{numresult}[one insider]\label{mru:num:N1}
(a) Among \(657\,977\) random admissible one-step states (\(N\in\{1,2,3,6\}\),
\(1-\alpha^2\) and \(1-q\) from \(10^{-5}\) to \(0.95\), cost parameter over fourteen
decades, pre-trade gap up to \(10^7\iota\)), \(92\,463\) one-insider states have
\(K_t>1\). On the \(37\,470\) of them whose next state is admissible, \eqref{mru:eq:P}
holds without exception, and \((K_{t+1}-1)/(K_t-1)\ge1.037\). Statements (i) to (iv) of
Lemma~\ref{mru:lem:viol} and (i) to (iii) of Proposition~\ref{mru:prop:N1} hold on all
violating states, and the automatic case of \eqref{mru:eq:P} on \(20\,087\).
(b) On the stable manifold of the stationary state in \(396\) random one-insider economies
the largest value of \(4\kappa_t-1\) is \(-2.1\cdot10^{-6}\) and the smallest pivot of the
tridiagonal test is \(0.501\). The supremum is approached in the far field
\(\gamma_t/\iota\to\infty\), where \(4\kappa_t\to1-\eta_{\mathrm L}^2\) with
\(\eta_{\mathrm L}\) the stationary value of the lot without a capacity cost.
\end{numresult}

\subsection{The gap certificate fails with a moving fundamental}

Theorem~\ref{igr:thm:lot} proves (G1) on every solution when \(\iota=0\).
Remark~\ref{igr:rem:scope} observes that the persistence step of that proof is lost when
\(\iota>0\); in the computations of Section~\ref{igr:sec} no violation had been found. One
exists.

\begin{numresult}[a solution that violates (G1)]\label{mru:num:G1}
Let \(N=1\), \(\Delta=1\), \(a=\frac12\ln2\) (so \(\alpha^2=\frac12\)),
\(\nu=-\ln0.999\), \(\sigma=1\), \(\Sigma=6a\), \(s=1\) (so \(\iota=1\)),
\(g_0=10^5\) and \(\tau=5\cdot10^{-5}\), that is \(T=10^4\) and capacity rent
\(k=3.52\cdot10^{-9}\). The solution has \(\gamma_5=801.4767\), \(y_5=0.29209988\),
\(y_6=0.29626856\) and
\[
 \rho_5-1=\frac{c_1\theta_6\phi_5g_5}{g_6}-1=+0.0013878 ,
\]
so (G1) fails at \(t=5\); it fails at \(t=3,4,5,6\), with \(\rho_t-1=+0.00014\),
\(+0.00085\), \(+0.00139\), \(+0.000005\). Two independent computations agree to
\(2\cdot10^{-8}\): forward shooting on the planar recursion of Section~\ref{mru:sec:planar}, and the
block-tridiagonal Newton solver used for the computed paths of Section~\ref{mod:jbs}, with
first-order residual
\(8\cdot10^{-15}\). On the same path \(4\kappa_t-1\le-0.163\), the smallest pivot of
Theorem~\ref{igr:thm:chain} is \(0.705\), and the path is an equilibrium. At this
\(\tau\), \(\rho_t>1\) while \(\gamma_t\) lies between about \(285\,\iota\) and
\(7600\,\iota\), so (G1) fails on every solution with \(\gamma_1\ge285\,\iota\); and in this
economy some solution violates (G1) for every \(\tau<0.191\). With
\(4\tau^2S/(N^2\iota)=10^{-6}\) the largest value of
\(\rho_t-1\) over all solutions is
\begin{center}
\begin{tabular}{lccccc}
\hline
\(\alpha^2\) & 0.1 & 0.3 & 0.5 & 0.7 & 0.9\\
\hline
\(q=0.99\) & \(-0.0050\) & \(-0.0064\) & \(-0.0078\) & \(-0.0090\) & \(-0.0099\)\\
\(q=0.999\) & \(+0.0042\) & \(+0.0029\) & \(+0.0014\) & \(+0.0001\) & \(-0.0008\)\\
\(q=0.9999\) & \(+0.0052\) & \(+0.0038\) & \(+0.0023\) & \(+0.0010\) & \(+0.0001\)\\
\hline
\end{tabular}
\end{center}
In \(1320\) random economies (G1) fails on some solution in \(19\) of the \(396\) with one
insider and in none of the \(924\) with two to \(25\) insiders, where the largest
\(\rho_t-1\) is \(-0.0046\).
\end{numresult}

The mechanism is the one that Remark~\ref{igr:rem:scope} anticipated. Far from the long-run gap the path
is close to the stationary lot, where \(\rho=q\theta\) is just below one when the deadline
is far. As the gap approaches its long-run level the fresh innovation \(\iota\) is a
growing part of \(\gamma_t\), the insider trades a larger share of it, \(y_t\) rises, and
\(\rho_t=q\vartheta_{t+1}\phi_t/\phi_{t+1}\) crosses one for a few batches before the
factor \(\vartheta_{t+1}\) pulls it down. The violation needs a patient market
(\(1-q\) of the order of \(10^{-3}\) or less per batch), a fundamental that reverts
within a few batches, cheap capacity, and a prior gap of several hundred times \(\iota\).
The numbers are floating point; no interval enclosure of the path was computed.

So for a moving fundamental (G1) cannot be the route to a theorem without a capacity
condition, and Lemma~\ref{mru:lem:viol}(i) explains why the scalar bound can: it fails
only where (G1) fails and, in addition, the price coefficient collapses.

\subsection{Uniqueness at a given report quality}\label{mru:sec:planar}

\begin{proposition}[the planar recursion]\label{mru:prop:planar}
Fix the primitives, \(s\) and \(\tau>0\), and put \(\chi=4\tau^2S/N^2\). On a solution
\(r_t^2=\chi y_t/(\gamma_t\phi_t^3)\), and \((\gamma_{t+1},y_{t+1})=F(\gamma_t,y_t)\), where
\(F\) is defined on \(\{\psi>0\}\) by \(\gamma'=\alpha^2\phi\gamma+\iota\),
\(\vartheta=\alpha^2\phi\gamma/\gamma'\), and \(y'\) the unique solution in \((0,1)\) of
\[
 \frac{r'}{(1+\eta')(1-r')}=\frac{q\,\vartheta\,\phi\,r}{\psi},\qquad
 r'=\frac{\sqrt{\chi y'/\gamma'}}{(1-y')^{3/2}},\quad \eta'=\frac{y'}{N(1-y')} .
\]
Conversely, if \(\iota>0\), an orbit of \(F\) from \(\gamma_1=\alpha^2g_0+\iota\) with \(\psi_t>0\) for all
\(t\) and \(\inf_ty_t>0\) is a solution, with
\(A_t=\theta_t\phi_t(1-r_t)/(2\lambda_t)\). Moreover:
\begin{enumerate}
\item[(i)] \(F\) is injective, with inverse given by \(g=(\gamma'-\iota)/\alpha^2\) and
\(y\) the unique root of \(\phi r=C(1-\eta-r)\), \(r=\sqrt{\chi y/g}/\phi\), where \(C\) is
the left side of the display divided by \(q(\gamma'-\iota)/\gamma'\). Two solutions at the
same \(\tau\) that agree in \((g_t,y_t)\) at one date agree at all dates. Solutions at a
given \(\tau\) and \(g_0\) are in one-to-one correspondence with the initial trade shares
\(y_1\) whose orbit stays admissible.
\item[(ii)] Let \(\iota>0\) and \(a>0\). An orbit that is not a solution fails in one of two ways:
\(\psi_t\le0\) at a finite date, or \(\inf_ty_t=0\), in which case \(A_t\) is unbounded.
\item[(iii)] The capacity condition is
\[
 k=\frac{2\tau^2S}{N}\,\av{\eta_t} .
\]
\end{enumerate}
\end{proposition}
\begin{proof}
The recursion is the second and third formulas of Lemma~\ref{igr:lem:id}(c) with part (b) of that
lemma. Let \(y'_0\in(0,1)\) be the point at which \(r'=1\). On \((0,y'_0)\) the left
side of the display increases from \(0\) to \(+\infty\), because \(r'/(1+\eta')\) is
proportional to \(\sqrt{y'}/(\sqrt{\phi'}\,\theta')\), which increases, and \(1/(1-r')\)
increases; on \([y'_0,1)\) it is negative or undefined, and the right side is positive. For the converse,
define \(A_t\) by the formula; the first-order condition and the value recursion are
equivalent to the two identities used, \(A_t\ge0\),
\(\upsilon_t=\theta_t(1-\psi_t)/(2z_t)>0\), and \(A_t\) is bounded because
\(\lambda_t^2=y_t\phi_t\gamma_t/S\) is bounded below when \(\inf y_t>0\)
(\(\gamma_t\ge\iota>0\), \(\phi_t>1/(N+1)\)). For \(\iota=0\) and \(\tau>0\) the converse
is empty: \(\inf_ty_t>0\) would give \(\gamma_{t+1}=\alpha^2\phi_t\gamma_t\to0\)
geometrically, while \(r_t<1\) gives \(y_t<\gamma_t\phi_t^3/\chi\to0\). The lot corner is
covered by Theorem~\ref{igr:thm:lot} instead. (i) In the inverse, \(\phi r\) increases in \(y\)
from \(0\), and \(1-\eta-r\) decreases on \((0,\frac N{N+1})\) from \(1\) to \(-r<0\)
(at \(y=\frac N{N+1}\), \(\eta=1\)), so it crosses zero strictly inside the interval and
the root is unique. (ii) If
\(\psi_t>0\) for all \(t\) and \(\inf_ty_t=0\) while \(A_t\) were bounded, then, since
\(\gamma_t\le\max(\gamma_1,\iota/(1-\alpha^2))\) is bounded for \(a>0\) and therefore
\(\lambda_t^2=y_t\phi_t\gamma_t/S\to0\) along a subsequence, \(\lambda_tA_t=\theta_t\phi_t(1-r_t)/2\) would tend to zero along it,
which forces \(r_t\to1\) there; but \(r_t^2\le\chi y_t(N+1)^3/\iota\to0\).
(iii) \((\tau z_t)^2\gamma_t=\tau^2b_t^2\gamma_t/N^2\) and \(b_t^2\gamma_t=Sy_t/\phi_t\).
\end{proof}

By (i) and (iii), uniqueness of the transition solution \((g_t,A_t,\tau)\) at a given rent
\(k\) is equivalent to two statements: (U1) for each \(\tau\) and \(g_0\) exactly one
initial share \(y_1\) has an admissible orbit; (U2) along the resulting family the map
\(\tau\mapsto\tau^2\av{\eta_t}\) is injective. Neither is proved here. The map \(F\) is not
monotone for a product order in any of thirty pairs of coordinates that were tried (the
sign of \(\partial y'/\partial\gamma\) changes), so the comparison argument that gives
(U1) for scalar recursions does not apply directly. Lemma~\ref{mru:lem:viol} and
Theorem~\ref{mru:thm:N2} give a first barrier on the upper side: an orbit with \(K_t>1\) at
some date leaves through \(\psi\le0\) at the next date if \(N\ge2\).

\begin{numresult}[evidence for uniqueness]\label{mru:num:uniq}
(a) In \(1320\) random economies the map \(y\mapsto y'-y\) on the stationary curve has one
sign change, and the stationary state is a saddle of \(F\) with real multipliers
\(0<\mu_{\mathrm s}<1<\mu_{\mathrm u}\). (b) In \(320\) pairs of an economy and an initial
gap (from \(\gamma_1=1.001\,\iota\) to \(3000\) times the long-run excess over \(\iota\)),
the exit of the orbit as a function of \(y_1\) on a grid of \(207\) values switches once,
from \(y_t\to0\) to \(\psi_t\le0\), and never back. (c) Forward shooting on \(y_1\) and
backward iteration of \(F^{-1}\) from the stable direction give the same orbit to
\(6\cdot10^{-15}\). (d) In \(12\) economies the rent \(k=2\tau^2S\av{\eta_t}/N\) along the
shot solution increases with \(\tau\) as \(\chi\) runs over seven decades, by a factor of
at least \(1.035\) between consecutive grid values.
\end{numresult}

\subsection{Scope}\label{mru:sec:scope}

Proved: Lemmas~\ref{mru:lem:forms} and~\ref{mru:lem:viol},
Corollary~\ref{mru:cor:weaker}, Theorem~\ref{mru:thm:N2},
Corollary~\ref{mru:cor:exist}, Propositions~\ref{mru:prop:N1}, \ref{mru:prop:red}
and~\ref{mru:prop:planar}, and Corollary~\ref{mru:cor:N1}. For two or more insiders the
round-trip question on the transition path is closed for all primitives. For one insider
it is closed when \(\alpha^2q^2\le\frac12\) and below the capacity
\(\sigma\sqrt{y^\sharp/(\gamma_{\max}\Delta)}\); beyond that it rests on property
\eqref{mru:eq:P}, which is proved for \(y_{t+1}\ge b^*(\alpha^2q)\) and observed, not
proved, for \(1-\alpha^2q^2\vartheta_{t+1}<y_{t+1}<b^*(\alpha^2q)\). The failure of (G1)
with a moving fundamental is a computed fact with two independent solvers, not an
interval-certified one. Uniqueness of the transition solution is reduced to (U1) and (U2)
and supported by computation only; the stationary case is Theorem~\ref{jmc:thm:mono}. The club's choice
of report quality along the transition is not addressed. The programs and their stored
output (35 checks) are distributed with this edition in
\nolinkurl{verification/generators/v400_moving_rt_uniq}.
\par\endgroup

\chapter[Beyond the linear class in Law III]{Beyond the linear class in Law III}\label{ch:beyond-linear}

\begingroup\sloppy
\providecommand{\E}{}\renewcommand{\E}{\mathbb E}
\providecommand{\Var}{}\renewcommand{\Var}{\operatorname{Var}}
\providecommand{\Cov}{}\renewcommand{\Cov}{\operatorname{Cov}}
\providecommand{\Gmax}{}\renewcommand{\Gmax}{G_{\max}}
\noindent
The baseline model and theorem are those of Chapter~\ref{sec:strategic}.
The strategic law of the deadline auction says that a second informed
trader earns a rent of order \(\sqrt\Delta\) when auctions are
\(\Delta\) apart, so that fast trading supports exactly one insider over
almost the whole range of research costs and leaves one third of the
prior variance in the price. That law is proved for identically informed
insiders who use linear Markov strategies. Both restrictions are
structural: with identical information the continuous-time limit has no
linear equilibrium at all, and nothing in the proof rules out nonlinear
equilibria. We test the two restrictions. For noisy private signals with
pairwise correlation \(\rho<1\) we derive the symmetric linear Markov
equilibrium recursion in discrete time, prove that the discrete
equilibrium exists, is unique in the class and converges as
\(\Delta\downarrow0\), and transfer the fixed-horizon solution of
\citet{backcaowillard2000} to the exponential deadline by the time
change \(t=1-e^{-2\nu T}\). The limit is regular: residual variance decays
like \(1/t\), and the duopoly rent is
\(\tfrac12\Gmax\sqrt{\kappa_2\theta_0}\,e^{\theta_0/2}E_1(\theta_0/2)\)
with \(\theta_0=(1-\rho)/(1+\rho)\), which is positive for every
\(\rho<1\) and vanishes as \(\rho\uparrow1\). The one-insider window and
the residual error \(1-\tfrac23\rho\) are therefore continuous at
\(\rho=1\) for every fixed cost, but the zero-cost corner is not: with a
pool of \(N\ge2\) entrants the iterated limit in which trading becomes
continuous first and the cost vanishes second equals \(\tfrac13\) at
\(\rho=1\) and tends to \(0\) as \(\rho\uparrow1\). For nonlinear
strategies we prove that the best response to a linear profile is linear
among all admissible strategies (in continuous time, at \(\rho=1\) and in
discrete time with \(\rho<1\)), and that the linear
equilibrium of the one-shot game with \(n\) insiders admits no
first-order polynomial deformation: the linearized equilibrium operator
is triangular with spectrum
\(\mu_k=(\tfrac n{n+1})^{k-1}(n^2-k^2)/(n+1)^2<1\). A binary-value
auction, solved in closed form for one period and numerically for the
dynamic game, tests the rent ordering outside the
Gaussian family. Under the same time change the continuous-time rent is
the incomplete-gamma profit formula of
\citet[Corollary~3]{backcaowillard2000}, and with it rent descent
\(\sqrt{n+1}\,\pi_{n+1}^c<\sqrt n\,\pi_n^c\) is proved for all \(n\ge1\)
and all \(\rho\in(0,1)\) in the continuous-time game. Every statement is
labelled as proved, proved in the continuous-time game only, or
numerical.
\par\medskip

\section{The question}\label{bl:sec:question}

The baseline model has one fact \(v\sim\mathcal N(0,\Sigma_0)\) that is
announced at an independent time \(L\sim\mathrm{Exp}(\nu)\). Batch
auctions take place at \(\Delta,2\Delta,\dots\); auction \(t\) takes
place with probability \(q^t\), \(q=e^{-\nu\Delta}\). Noise traders
submit independent orders \(u_t\sim\mathcal N(0,s^2)\),
\(s^2=\sigma^2\Delta\). A competitive market maker sets
\(p_t=\E[v\mid y_1,\dots,y_t]\), where \(y_t\) is the aggregate order
flow. An order \(x\) submitted at auction \(t\) earns \(x(v-p_t)\). With
\(n\) insiders who know \(v\) exactly and use strategies
\(x_{i,t}=\beta_t(v-p_{t-1})\), the baseline theorem states that the
unique equilibrium in this class has \(\Sigma_t=\Sigma_0 r^t\), where
\(r=r_n^*(q)\) is the unique root in \((\tfrac1{n+1},1)\) of
\begin{equation}\label{bl:eq:root}
 (n+1)r-1=q\,r^{3/2}\bigl(1+(n-1)r\bigr),
\end{equation}
and per-insider profit and lifetime-weighted error
\[
 \pi_n(\Delta)=\frac{\sigma\sqrt{\Sigma_0\Delta}}{n}\,
 \frac{q\sqrt{r(1-r)}}{1-q\sqrt r},\qquad
 f_n(q)=\frac{1-q}{1-q\,r}.
\]
Write \(\Gmax=\sigma\sqrt{\Sigma_0/(2\nu)}\). Three consequences carry
the strategic law: strict descent \(\pi_n>\pi_{n+1}\); the monopoly
window \(\pi_2(\Delta)<k<\pi_1(\Delta)\), which for every cost
\(0<k<\Gmax\) holds for all small \(\Delta\) because
\(\pi_2=O(\sqrt\Delta)\) and \(\pi_1\to\Gmax\); and the limit
\(f_1\to\tfrac13\) of the error with one insider.

Two restrictions stand behind these statements. All insiders hold the
same information, and the equilibrium is sought among symmetric linear
Markov strategies. The first restriction is not innocuous. \citet{backcaowillard2000} show that with identical information there is no linear
equilibrium in continuous time, and that one exists when signals are
imperfectly correlated. The rate \(\pi_2=O(\sqrt\Delta)\) is the
discrete shadow of that nonexistence. It is therefore natural to ask
whether the window and the one-third limit are properties of the economy
or of the knife edge \(\rho=1\). The second restriction leaves open
whether a nonlinear deviation is profitable and whether nonlinear
equilibria exist.

Section~\ref{bl:sec:hetero} treats heterogeneous signals in discrete time,
Section~\ref{bl:sec:ct} solves the continuous-time limit in closed form,
Section~\ref{bl:sec:limits} states what survives and what does not in each
order of limits, Section~\ref{bl:sec:nonlinear} treats nonlinear
strategies, Section~\ref{bl:sec:numerics} reports the numerical
verification, Section~\ref{bl:sec:scope} lists every assumption and
open point, and Section~\ref{mod:rd} proves rent descent with dispersed
signals in continuous time. The discrete recursion is the model of \citet{fosterviswanathan1996} with a geometric deadline, and the continuous-time
solution is that of \citet{backcaowillard2000} transferred to an
exponential deadline by the time change \(t=1-e^{-2\nu T}\). What is
added here is the random-deadline reading, the proof of rent descent,
its interaction with entry, and the order-of-limits analysis.
\citet{choilarsen2026} prove existence of the discrete-time equilibrium of
\citet{fosterviswanathan1996} on a fixed finite horizon and its convergence
to the equilibrium of \citet{backcaowillard2000} as the mesh shrinks. Their
argument uses the terminal date. A geometric deadline has no terminal date,
and Theorems~\ref{dh:thm:H}, \ref{dh:thm:exist}, \ref{dh:thm:unique}
and~\ref{dh:thm:limit} are the counterpart of their result for that case;
neither setting contains the other.

\section{Heterogeneous signals in discrete time}\label{bl:sec:hetero}

\subsection{Reduction to a common gap and idiosyncratic components}

\begin{assumption}[signals]\label{bl:ass:signals}
Insider \(i\in\{1,\dots,n\}\) observes \(s_i=v+\varepsilon_i\) before
the first auction, where
\(\varepsilon_1,\dots,\varepsilon_n\sim\mathcal N(0,\sigma_\varepsilon^2)\)
are independent of each other, of \(v\), of the noise orders and of
\(L\). The pairwise signal correlation is
\(\rho=\Sigma_0/(\Sigma_0+\sigma_\varepsilon^2)\in(0,1]\). The count
\(n\) is public.
\end{assumption}

Put \(\bar s=\tfrac1n\sum_i s_i\) and
\[
 \kappa_n=\frac{n\Sigma_0}{n\Sigma_0+\sigma_\varepsilon^2}=\frac{n\rho}{1+(n-1)\rho},
 \qquad \tilde v=\E[v\mid s_1,\dots,s_n]=\kappa_n\bar s,
 \qquad S_0=\Var(\tilde v)=\kappa_n\Sigma_0 .
\]
The residual \(v-\tilde v\) has variance \((1-\kappa_n)\Sigma_0\) and is
independent of all signals and of the noise.

\begin{lemma}[tradable value]\label{bl:lem:tradable}
For any strategies of the insiders, \(p_t=\E[\tilde v\mid\mathcal F_t]\),
where \(\mathcal F_t\) is the public history, and the expected profit of
an order \(x\) placed by insider \(i\) at auction \(t\) equals
\(\E[x(\tilde v-p_t)]\). The price error satisfies
\(\E(v-p_t)^2=(1-\kappa_n)\Sigma_0+\E(\tilde v-p_t)^2\).
\end{lemma}
\begin{proof}
Orders and prices before the announcement are functions of the signals,
the noise orders and private randomization, all independent of
\(v-\tilde v\), which has mean zero.
\end{proof}

Define the idiosyncratic components
\begin{gather*}
 e_i:=\kappa_n(s_i-\bar s)=\kappa_n(\varepsilon_i-\bar\varepsilon),
 \qquad \sum_i e_i=0,\\
 \Var(e_i)=(n-1)\tau^2,\qquad \Cov(e_i,e_j)=-\tau^2\ (i\ne j),\qquad
 \tau^2:=\frac{\kappa_n^2\sigma_\varepsilon^2}{n}.
\end{gather*}
The vector \((e_i)\) is Gaussian and uncorrelated with \(\bar s\), hence
independent of \(\tilde v\). Write
\[
 \chi:=(n-1)\tau^2,\qquad
 \theta_0:=\frac{\chi}{S_0}=\frac{(n-1)(1-\rho)}{1+(n-1)\rho},
\]
so that \(\theta_0=0\) exactly when \(\rho=1\) or \(n=1\).

\begin{definition}[strategy class]\label{bl:def:class}
A symmetric linear Markov profile is a deterministic positive sequence
\((\beta_t)\) with
\[
 x_{i,t}=\beta_t\,z_{i,t-1},\qquad z_{i,t}:=\kappa_n s_i-p_t .
\]
Since \(\E[s_i\mid\mathcal F_t]=p_t/\kappa_n\), the order is proportional
to the public surprise of the insider's own signal. The pricing rule is
\(p_t=p_{t-1}+\lambda_t y_t\). Admissible deviations of a single insider
are adapted to his information, square integrable at each date, and have
absolutely summable survival-weighted expected gains.
\end{definition}

On the path of such a profile, \(z_{i,t}=w_t+e_i\) with
\(w_t:=\tilde v-p_t\), and the aggregate insider order is
\(\sum_i\beta_t z_{i,t-1}=n\beta_t w_{t-1}\), because the idiosyncratic
components cancel. The market maker therefore faces a Gaussian filtering
problem for \(\tilde v\) alone. With \(S_t:=\E w_t^2\),
\begin{equation}\label{bl:eq:filter}
 \lambda_t=\frac{n\beta_tS_{t-1}}{n^2\beta_t^2S_{t-1}+s^2},\qquad
 r_t:=\frac{S_t}{S_{t-1}}=1-n\ell_t,\qquad \ell_t:=\lambda_t\beta_t,\qquad
 s^2\lambda_t^2=r_t(1-r_t)S_{t-1}.
\end{equation}
The idiosyncratic components are never revealed by the flow. The
insider's regression coefficient of the gap on his own state is
\[
 \phi_t:=\frac{\Cov(w_t,z_{i,t}\mid\mathcal F_t)}{\Var(z_{i,t}\mid\mathcal F_t)}
 =\frac{S_t}{S_t+\chi}=\frac1{1+\theta_t},\qquad
 \theta_t:=\frac{\chi}{S_t}=\frac{\theta_{t-1}}{r_t}.
\]
As the common gap is traded away, \(\theta_t\) grows and each insider's
state becomes dominated by his own idiosyncratic component. This is the
mechanism of \citet{fosterviswanathan1996}: the residual signals become
negatively correlated, and each insider trades less because part of what
he sees is noise that his rivals will trade against.

\subsection{The deviating insider's state}

Fix a profile and let insider \(i\) use arbitrary admissible orders
\(x_t\). Define the hypothetical flow and price that would have obtained
had he followed the profile:
\[
 y_t^*:=y_t-x_t+\beta_t(\kappa_ns_i-p^*_{t-1})+(n-1)\beta_t(p_{t-1}-p^*_{t-1}),
 \qquad p_t^*:=p_{t-1}^*+\lambda_ty_t^*,\qquad p_0^*=p_0 .
\]

\begin{lemma}[sufficient statistics]\label{bl:lem:state}
(i) \(y_t^*=n\beta_t(\tilde v-p^*_{t-1})+u_t\). The process
\((y^*_t,p^*_t)\) does not depend on the deviation and has the law of
the on-path flow and price.
(ii) The information of insider \(i\) after auction \(t\) is generated
by \(s_i\), \(y^*_1,\dots,y^*_t\) and his own randomization.
(iii) With \(z_t:=\kappa_ns_i-p_t^*\) and \(d_t:=p_t^*-p_t\), the
conditional law of \(\tilde v-p_t^*\) given his information is
\(\mathcal N(\phi_tz_t,(1-\phi_t)S_t)\), and
\begin{align}
 z_t&=z_{t-1}-\lambda_ty_t^*, &
 y_t^*\mid\text{info}&\sim\mathcal N\bigl(n\beta_t\phi_{t-1}z_{t-1},\,n^2\beta_t^2(1-\phi_{t-1})S_{t-1}+s^2\bigr),\label{bl:eq:zdyn}\\
 d_t&=B_td_{t-1}+\lambda_t(\beta_tz_{t-1}-x_t), &
 B_t&:=1-(n-1)\ell_t .\label{bl:eq:ddyn}
\end{align}
(iv) The conditional expected gain of the order \(x_t\) is
\(x_t\bigl(\phi_{t-1}r_tz_{t-1}+d_t\bigr)\).
\end{lemma}
\begin{proof}
The actual flow is
\(y_t=x_t+\beta_t\sum_{j\ne i}(\kappa_ns_j-p_{t-1})+u_t\). Substituting
into the definition of \(y_t^*\) gives
\(y_t^*=\beta_t\sum_j(\kappa_ns_j-p^*_{t-1})+u_t=n\beta_t(\tilde v-p^*_{t-1})+u_t\),
which proves (i) by induction. The map from
\((y_1,\dots,y_t)\) to \((y_1^*,\dots,y_t^*)\) is a bijection given
\(s_i\) and the insider's own orders, which proves (ii). For (iii),
conditionally on \(y^*_1,\dots,y^*_t\) the gap \(\tilde v-p_t^*\) is
\(\mathcal N(0,S_t)\) and independent of \(e_i\), and
\(z_t=(\tilde v-p_t^*)+e_i\); Gaussian projection gives the conditional
law, and \eqref{bl:eq:zdyn} follows. Subtracting the two price recursions
gives \(d_t-d_{t-1}=\lambda_t(y_t^*-y_t)\), which is \eqref{bl:eq:ddyn}.
For (iv), \(\tilde v-p_t=(\tilde v-p_t^*)+d_t\) and
\(\E[\tilde v-p_t^*\mid\text{info before }u_t]=\phi_{t-1}z_{t-1}(1-n\ell_t)\).
\end{proof}

The state \((z,d)\) is two-dimensional. The first coordinate is the
insider's signal surprise along the hypothetical path; the second is the
price displacement that he has caused and that only he knows. On the
path \(d\equiv0\). At \(\rho=1\) one has \(\phi\equiv1\) and the state
collapses to the single gap \(z+d\).

\subsection{The equilibrium recursion}

\begin{theorem}[heterogeneous-signal recursion]\label{bl:thm:recursion}
Let Assumption~\ref{bl:ass:signals} hold with \(n\ge2\). In every
equilibrium in the class of Definition~\ref{bl:def:class} with finite
continuation values, \(\lambda_t>0\), \(0<r_t<1\), and for every
\(t\ge1\)
\begin{equation}\label{bl:eq:rec}
 \frac{n\phi_{t-1}-(1-r_t)(1+n\phi_{t-1})}
 {\sqrt{1-r_t}\,\bigl(1-(1-r_t)\phi_{t-1}\bigr)}
 \;=\;
 q\,\phi_t\,\frac{\sqrt{r_{t+1}}\,\bigl(1+(n-1)r_{t+1}\bigr)}{\sqrt{1-r_{t+1}}},
 \qquad \phi_t=\frac1{1+\theta_t},\quad \theta_t=\frac{\theta_{t-1}}{r_t}.
\end{equation}
The marginal value of displacement along the path is
\(\partial_dV_t(z,0)=b_tz\) with
\begin{equation}\label{bl:eq:b}
 \lambda_tb_t=B_t\,\phi_{t-1}\,r_t=\frac{\phi_{t-1}\,r_t\,\bigl(1+(n-1)r_t\bigr)}{n}.
\end{equation}
Per-insider expected profit and the lifetime-weighted price error are
\begin{equation}\label{bl:eq:profit}
 \pi_n(\rho,\Delta)=\frac{s}{n}\sum_{t\ge1}q^t\sqrt{r_t(1-r_t)S_{t-1}},\qquad
 \frac{\bar V_n(\rho,\Delta)}{\Sigma_0}=(1-\kappa_n)+\kappa_n(1-q)\sum_{t\ge0}q^t\frac{S_t}{S_0}.
\end{equation}
At \(\rho=1\), \eqref{bl:eq:rec} is the baseline recursion, whose only
admissible solution is the constant root of \eqref{bl:eq:root}.
\end{theorem}

\begin{proof}
Positivity of \(\lambda_t\) follows as in the baseline: with zero or
negative impact a single order at a nonzero expected gap followed by
abstention earns unbounded gains. Then \(0<r_t<1\) by
\eqref{bl:eq:filter}.

Let \(V_t(z,d)\) be the value of insider \(i\) at the start of auction
\(t\), conditional on that auction taking place. By
Lemma~\ref{bl:lem:state},
\begin{equation}\label{bl:eq:bellman}
 V_t(z,d)=\sup_x\Bigl\{x\bigl(\phi_{t-1}r_tz+B_td+\ell_tz-\lambda_tx\bigr)
 +q\,\E V_{t+1}\bigl(z',\,B_td+\ell_tz-\lambda_tx\bigr)\Bigr\},
\end{equation}
where \(z'\) is given by \eqref{bl:eq:zdyn} and
\(\E z'=(1-n\ell_t\phi_{t-1})z\).
Consider the deviation that changes the order at date \(t\) only and
then follows the linear rule \(x_j=\beta_j(z_{j-1}+d_{j-1})\), that is,
the profile strategy evaluated at the actual price. Its continuation
payoff \(V^\pi_{t+1}(z,d)\) is a finite quadratic form, because all
state dynamics are linear with Gaussian shocks and values are finite by
hypothesis. Write \(b_{t+1}z:=\partial_dV^\pi_{t+1}(z,0)\). Optimality
of the profile against this deviation requires the derivative of the
bracket in \eqref{bl:eq:bellman} with respect to \(x\) to vanish at
\(x=\beta_tz\), \(d=0\):
\begin{equation}\label{bl:eq:foc}
 \phi_{t-1}-\ell_t(1+n\phi_{t-1})=q\,\lambda_t\,b_{t+1}\,(1-n\ell_t\phi_{t-1}).
\end{equation}
Differentiating the same bracket with respect to \(d\) at \(d=0\), and
using that the derivative with respect to \(x\) vanishes, gives
\[
 b_t=B_t\bigl(\beta_t+q\,b_{t+1}(1-n\ell_t\phi_{t-1})\bigr).
\]
Multiplying by \(\lambda_t\) and inserting \eqref{bl:eq:foc},
\(\lambda_tb_t=B_t\bigl(\ell_t+\phi_{t-1}-\ell_t(1+n\phi_{t-1})\bigr)=B_t\phi_{t-1}(1-n\ell_t)\),
which is \eqref{bl:eq:b}. Substituting \eqref{bl:eq:b} at \(t+1\) into
\eqref{bl:eq:foc}, multiplying by \(n\), and using
\(\lambda_t/\lambda_{t+1}=\sqrt{(1-r_t)/(r_{t+1}(1-r_{t+1}))}\) from
\eqref{bl:eq:filter} gives \eqref{bl:eq:rec}.

On the path the expected gain of insider \(i\) at auction \(t\) is
\(\beta_t\phi_{t-1}r_t\,\E z_{t-1}^2=\beta_tr_tS_{t-1}\), since
\(\phi_{t-1}\E z_{t-1}^2=S_{t-1}\). By \eqref{bl:eq:filter},
\(n\beta_tr_tS_{t-1}=s\sqrt{r_t(1-r_t)S_{t-1}}\), which gives the
profit. The error formula is Lemma~\ref{bl:lem:tradable}. At \(\rho=1\),
\(\phi\equiv1\) and \eqref{bl:eq:rec} reads
\(((n+1)r_t-1)/(r_t\sqrt{1-r_t})=q\sqrt{r_{t+1}}(1+(n-1)r_{t+1})/\sqrt{1-r_{t+1}}\),
the baseline recursion.
\end{proof}

\begin{proposition}[verification and uniqueness of the best response]\label{bl:prop:verify}
Let \((r_t)\) solve \eqref{bl:eq:rec} with \(0<r_t<1\), and define
\(C_t:=\lambda_tc_t\) and \(\tilde A_t:=\lambda_ta_t\) by the backward
recursions
\[
 C_t=\frac{B_t^2}{4\bigl(1-q\tfrac{\lambda_t}{\lambda_{t+1}}C_{t+1}\bigr)},\qquad
 \tilde A_t=\ell_t\phi_{t-1}r_t+q\,\frac{\lambda_t}{\lambda_{t+1}}\,\tilde A_{t+1}\,(1-n\ell_t\phi_{t-1})^2 .
\]
Suppose that bounded solutions exist with finite \(k_t\) below,
\(q^t\bigl(a_{t+1}(S_t+\chi)+k_{t+1}\bigr)\to0\), and
\begin{equation}\label{bl:eq:H}
 \text{(H1)}\quad K_t:=q\,\frac{\lambda_t}{\lambda_{t+1}}\,C_{t+1}<1,\qquad
 \text{(H2)}\quad 4\tilde A_tC_t\ \ge\ \bigl(B_t\phi_{t-1}r_t\bigr)^2
 \qquad\text{for all }t .
\end{equation}
Then the profile is an equilibrium against all admissible deviations,
the value function is
\(V_t(z,d)=a_tz^2+b_tzd+c_td^2+k_t\) with
\(k_t=q\bigl(k_{t+1}+a_{t+1}\Var(z_t\mid z_{t-1})\bigr)\), and the best
response is the linear rule
\[
 x_t=\beta_tz_{t-1}+\gamma_td_{t-1},\qquad
 \gamma_t=\frac{B_t(1-2K_t)}{2\lambda_t(1-K_t)},
\]
which is almost surely unique. In particular no nonlinear,
path-dependent or randomized deviation is profitable.
\end{proposition}

\begin{proof}
Insert the quadratic form into \eqref{bl:eq:bellman}. The bracket is a
quadratic in \(x\) with second derivative \(-2\lambda_t(1-K_t)<0\) by
(H1), so the maximizer is unique and linear in \((z,d)\). Matching
coefficients: the coefficient of \(z\) in the maximizer is \(\beta_t\)
if and only if \eqref{bl:eq:foc} holds, which is \eqref{bl:eq:rec}; the
coefficient of \(d\) is \(\gamma_t\); the envelope identity
\(\partial_dV_t=B_t\bigl(x+q\,\partial_dV_{t+1}\bigr)\) at the maximizer
gives \eqref{bl:eq:b} and, with \(d'=B_td/(2(1-K_t))\) under the optimal
rule, \(2c_t=B_t^2/(2\lambda_t(1-K_t))\), the recursion for \(C_t\); the
coefficients of \(z^2\) and the constant give those for \(a_t\) and
\(k_t\). Hence \(V\) solves the Bellman equation. For an admissible
deviation, iterating the Bellman inequality gives
\[
 \E\sum_{j=1}^{J}q^{j}\,\text{gain}_j\ \le\ q\,V_1(z_0,0)-q^{J+1}\,\E V_{J+1}(z_J,d_J).
\]
By (H2) the quadratic part of \(V\) is positive semidefinite and
\(k_t\ge0\), so the last term is nonpositive and may be dropped;
admissibility lets \(J\to\infty\). On the path equality holds at every
step and
\(q^{J+1}\E V_{J+1}(z_J,0)=q^{J+1}\bigl(a_{J+1}(S_J+\chi)+k_{J+1}\bigr)\to0\).
Uniqueness follows from strict concavity at every date.
\end{proof}

\begin{remark}[status of (H1) and (H2)]\label{bl:rem:H}
At \(\rho=1\) the value function is \(H_t(z+d)^2\), (H2) holds with
equality and (H1) is the baseline second-order condition \(A_t<1\). For
\(\rho<1\) both conditions are proved along every equilibrium path in
Theorem~\ref{dh:thm:H}, (H1) with \(K_t<\tfrac12\). In continuous time
the analogue of (H1) holds with a strict margin proportional to
\(\theta\), and the analogue of (H2) is Theorem~\ref{bl:thm:ct}.
\end{remark}

\subsection{Selection of the path: a saddle at infinity}

For \(\rho<1\) the recursion \eqref{bl:eq:rec} is a two-dimensional
autonomous map \((\theta_{t-1},r_t)\mapsto(\theta_t,r_{t+1})\). There is
no stationary solution, because \(\theta_t\) increases. The equilibrium
is selected at infinity.

\begin{proposition}[long-run behaviour]\label{bl:prop:saddle}
Let \(\rho<1\), \(n\ge2\), and let \((r_t)\) be an equilibrium path.
\begin{enumerate}
\item \(S_t\to0\). A path with \(\lim S_t>0\) is not an equilibrium.
\item Put \(x_t:=(1-r_t)/(n\phi_{t-1})\). As \(\phi_t\to0\) the
 recursion \eqref{bl:eq:rec} tends to the one-dimensional map
 \(x_{t+1}=q^2x_t/(1-x_t)^2\), whose fixed points on \([0,1)\) are \(0\),
 attracting with multiplier \(q^2\), and \(1-q\), repelling with
 multiplier \((2-q)/q>1\).
\item If \(x_t\) converges along the path, its limit is \(1-q\), and
 consequently
 \[
  S_t\sim\frac{\chi}{n(1-q)\,t}\qquad(t\to\infty).
 \]
\end{enumerate}
\end{proposition}

\begin{proof}
(1) Suppose \(S_t\to S_\infty>0\). Then \(\sum(1-r_t)<\infty\),
\(\phi_t\to\phi_\infty>0\), and \eqref{bl:eq:rec} gives
\((1-r_{t+1})/(1-r_t)\to q^2\), hence \(\lambda_{t+1}/\lambda_t\to q\)
by \eqref{bl:eq:filter}. The survival-weighted on-path continuation value
\(q^t\,\E V_t\) tends to zero as the tail of a convergent sum. Consider
the deviation that at a late date \(t\) submits
\(x=\phi_{t-1}z/(2\lambda_t)\) and abstains afterwards. By
Lemma~\ref{bl:lem:state}(iv) with \(\ell_t\to0\) its expected gain at date
\(t\) is \((1+o(1))\,\phi_\infty^2\,\E z^2/(4\lambda_t)\). Since
\(q^t/\lambda_t\) is bounded away from zero, the survival-weighted gain
does not vanish, and the deviation is profitable for large \(t\).

(2) With \(1-r_t=n\phi_{t-1}x_t\) and \(\phi\to0\), the left side of
\eqref{bl:eq:rec} is
\(\sqrt{n\phi_{t-1}}\,(1-x_t)/\sqrt{x_t}\,(1+O(\phi))\) and the right
side is \(q\sqrt{n\phi_t}/\sqrt{x_{t+1}}\,(1+O(\phi))\), with
\(\phi_t/\phi_{t-1}\to1\). The fixed points and multipliers of
\(x\mapsto q^2x/(1-x)^2\) are elementary:
the derivative is \(q^2(1+x)/(1-x)^3\), equal to \(q^2\) at \(0\) and to
\((2-q)/q\) at \(1-q\).

(3) By (1), \(\phi_t\to0\), so by (2) a limit of \(x_t\) in
\([0,1)\) is a fixed point of the limit map, that is \(0\) or \(1-q\).
If \(x_t\to0\), then (2) gives \(x_{t+1}/x_t\to q^2\), so
\(1-r_t=n\phi_{t-1}x_t\) is summable and \(S_\infty>0\), contradicting
(1). Hence the limit is \(1-q\), and
\(S_{t-1}-S_t=(1-r_t)S_{t-1}\sim n(1-q)S_{t-1}^2/\chi\) gives the rate.
\end{proof}

\begin{remark}[the path]\label{bl:rem:path}
Proposition~\ref{bl:prop:saddle} assumes in part (3) that \(x_t\)
converges. The assumption is removed below: the equilibrium path exists,
is unique, lies on a monotone curve \(r_t=R(\theta_{t-1})\) with
\(R(0+)=r_n^*(q)\), and satisfies \(x_t\to 1-q\)
(Theorems~\ref{dh:thm:exist}, \ref{dh:thm:unique} and
\ref{dh:thm:long}).
\end{remark}

\subsection{Normal form of the recursion}\label{dh:sec:normal}

The recursion has an order structure that settles the second-order
conditions, existence and uniqueness without any smallness condition on
\(\Delta\) or on \(1-\rho\). Fix \(n\ge2\), \(\Delta>0\),
\(q=e^{-\nu\Delta}\), \(\rho\in(0,1)\) and \(\chi>0\), and choose units of
time with \(\nu=1\).
Put
\[
 m_t:=1-r_t,\quad r_t=\frac{S_t}{S_{t-1}},\quad \theta_t=\frac{\chi}{S_t}=\frac{\theta_{t-1}}{1-m_t},\quad
 \phi_{t-1}=\frac1{1+\theta_{t-1}},\quad \tilde x_t:=\frac{m_t(1+\theta_{t-1})}{1-m_t},
\]
\[
 G(m):=\sqrt{\frac{1-m}{m}}\,\bigl(n-(n-1)m\bigr),\qquad m\in(0,1].
\]
$G$ is strictly decreasing from $+\infty$ to $0$.

\begin{lemma}[normal form]\label{dh:lem:normal}
The recursion \eqref{bl:eq:rec} is equivalent to
\begin{equation}\label{dh:E}
 q\sqrt{m_t}\,G(m_{t+1})=n-\tilde x_t,\qquad t\ge1 .
\end{equation}
Consequently every solution has $\tilde x_t<n$, hence $m_t<n/(n+1+\theta_{t-1})$, and in particular
$r_t>1/(n+1)$.
\end{lemma}
\begin{proof}
Write $r=r_t$, $m=m_t$, $\phi=\phi_{t-1}$, $w=1-m\phi$. Then $\phi_t=r\phi/w$. The left side of
the recursion \eqref{bl:eq:rec} is $(n\phi r-m)/(\sqrt m\,w)$ and its right side is $q\phi_tG(m_{t+1})$. Multiplying
by $\sqrt m\,w/(r\phi)$ gives \eqref{dh:E}, since $\tilde x_t=m/(r\phi)$. The bounds follow from $G>0$
on $(0,1)$.
\end{proof}

At $\theta=0$ the stationary version of \eqref{dh:E} is
$n-m/(1-m)=q\sqrt m\,G(m)$. In $r=1-m$ it reads $(n+1)r-1=qr^{3/2}(1+(n-1)r)$; the difference
of the two sides is concave, negative at $0$ and positive at $1$, so the root is unique. It is
$m^*=1-r_n^*(q)$.

\subsection{The second-order inequalities}\label{dh:sec:H}

Let $(m_t)_{t\ge1}$, $m_t\in(0,1)$, be \emph{any} solution of \eqref{dh:E} with
$\theta_0>0$; no transversality condition is used in Theorem~\ref{dh:thm:H}(1). Set
$\ell_t=m_t/n$, $B_t=1-(n-1)\ell_t=r_t+\ell_t$, $w_t=1-m_t\phi_{t-1}$ and
$\varrho_t:=\lambda_t/\lambda_{t+1}=\bigl(m_t/(r_{t+1}m_{t+1})\bigr)^{1/2}$. A direct computation
shows that \eqref{dh:E} is the same as
\begin{equation}\label{dh:foc}
 q\,\varrho_t\,r_{t+1}B_{t+1}=\frac{\phi_{t-1}r_t-\ell_t}{\phi_{t-1}r_t}=\frac{n-\tilde x_t}{n}.
\end{equation}

\begin{theorem}[the conditions of Proposition~\ref{bl:prop:verify}]\label{dh:thm:H}
\begin{enumerate}
\item The recursion $C_t=B_t^2/\bigl(4(1-q\varrho_tC_{t+1})\bigr)$ has a solution with
\begin{equation}\label{dh:H1}
 K_t:=q\varrho_tC_{t+1}\ \le\ \frac{n-\tilde x_t}{2n}\ <\ \frac12,\qquad
 y_t:=1-K_t\ \ge\ \frac{B_t}{2r_t}\qquad(t\ge1).
\end{equation}
It is the limit of the finite-horizon solutions.
\item Let $\tilde A_t$ solve
$\tilde A_t=\ell_t\phi_{t-1}r_t+q\varrho_tw_t^2\tilde A_{t+1}$ and put
$E_t:=\tilde A_t-\phi_{t-1}^2r_t^2y_t$. Then
\begin{equation}\label{dh:sos}
 E_t=q\varrho_tw_t^2E_{t+1}
 +q\varrho_t\,\phi_{t-1}^2r_t^2\,\frac{(2r_{t+1}y_{t+1}-B_{t+1})^2}{4y_{t+1}} .
\end{equation}
Hence, if $\tilde A$ is bounded and $\prod_{j=t}^{J}q\varrho_jw_j^2\to0$ as $J\to\infty$, then
$E_t\ge0$, that is $4\tilde A_tC_t\ge(B_t\phi_{t-1}r_t)^2$.
\end{enumerate}
\end{theorem}
\begin{proof}
(1) Note $B_t\le 2r_t$ because $r_t\ge1/(n+1)$. Fix a horizon $T$, set $C^T_{T+1}=0$ and recurse
backward. At $t=T$, $y_T=1\ge B_T/(2r_T)$. Suppose $y_{t+1}\ge B_{t+1}/(2r_{t+1})$. By
\eqref{dh:foc},
\[
 K_t=\frac{q\varrho_tB_{t+1}^2}{4y_{t+1}}\le\frac{q\varrho_tr_{t+1}B_{t+1}}{2}
 =\frac12-\frac{\ell_t}{2\phi_{t-1}r_t}\le\frac12-\frac{\ell_t}{2r_t},
\]
so $y_t=1-K_t\ge (r_t+\ell_t)/(2r_t)=B_t/(2r_t)$. This closes the induction. $C_t^T$ is positive,
increasing in $T$ (the map $C_{t+1}\mapsto C_t$ is increasing) and bounded, and the bounds pass
to the limit.

(2) Use $\phi_t=r_t\phi_{t-1}/w_t$, so that $w_t^2\phi_t^2=r_t^2\phi_{t-1}^2$, and
$\tilde A_{t+1}=E_{t+1}+\phi_t^2r_{t+1}^2y_{t+1}$, $1-y_t=q\varrho_tB_{t+1}^2/(4y_{t+1})$:
\begin{align*}
 E_t&=q\varrho_tw_t^2E_{t+1}+\ell_t\phi_{t-1}r_t-\phi_{t-1}^2r_t^2
 +q\varrho_t\phi_{t-1}^2r_t^2\Bigl(r_{t+1}^2y_{t+1}+\frac{B_{t+1}^2}{4y_{t+1}}\Bigr).
\end{align*}
The bracket equals $r_{t+1}B_{t+1}+\allowbreak(2r_{t+1}y_{t+1}-B_{t+1})^2/(4y_{t+1})$, and by
\eqref{dh:foc} the term $q\varrho_t\allowbreak\phi_{t-1}^2\allowbreak r_t^2\allowbreak r_{t+1}B_{t+1}$ equals
$\phi_{t-1}^2r_t^2-\ell_t\phi_{t-1}r_t$. The three terms without a square cancel.
\end{proof}

\begin{remark}
At $\rho=1$ ($\phi\equiv1$, constant path) one has $y=B/(2r)$, the square in \eqref{dh:sos}
vanishes and H2 is an equality, as it must. The identity \eqref{dh:sos} is the discrete
counterpart of the differential equation for $a-\phi^2/(2\lambda)$ in continuous time.
\end{remark}

\subsection{Existence and uniqueness of the equilibrium path}\label{dh:sec:path}

\paragraph{The graph transform.}

Let $\mathcal P$ be the set of continuous nonincreasing $\mu:(0,\infty)\to(0,1)$. A curve
$\mu\in\mathcal P$ is invariant for \eqref{dh:E} if $m=\mu(\theta)$, $m'=\mu(\theta/(1-m))$
satisfy it. Define $T\mu(\theta)$ as the root $m$ of
\begin{equation}\label{dh:T}
 \Phi_\mu(m,\theta):=\frac{m(1+\theta)}{1-m}+q\sqrt m\,G\Bigl(\mu\Bigl(\frac{\theta}{1-m}\Bigr)\Bigr)=n .
\end{equation}

\begin{lemma}\label{dh:lem:T}
(i) For $\mu\in\mathcal P$, $T\mu$ is well defined, $T\mu\in\mathcal P$,
$T\mu(\theta)<n/(n+1+\theta)$, and $\theta/(1-T\mu(\theta))$ is strictly increasing.
(ii) $\mu_1\ge\mu_2$ implies $T\mu_1\ge T\mu_2$.
(iii) Consequently, for $\theta_1<\theta_2$ and $\mu=T\mu_0$,
\begin{equation}\label{dh:lip}
 0\le\mu(\theta_1)-\mu(\theta_2)\le(1-\mu(\theta_1))\,\frac{\theta_2-\theta_1}{\theta_1}.
\end{equation}
\end{lemma}
\begin{proof}
(i) $\Phi_\mu$ is continuous, strictly increasing in $m$ from $0$ to $\infty$, because
$G\circ\mu$ is nondecreasing. So the root is unique. Use the variable
$\theta'=\theta/(1-m)$. Equation \eqref{dh:T} becomes
\[
 m\Bigl(\theta'+\frac1{1-m}\Bigr)+q\sqrt m\,G(\mu(\theta'))=n .
\]
For each $\theta'>0$ it has a unique root $\hat m(\theta')$, which is continuous and strictly
decreasing in $\theta'$. Then $\theta=\theta'(1-\hat m(\theta'))$ is continuous and strictly
increasing, tends to $0$ with $\theta'$, and tends to $\infty$ because
$\hat m\le n/\theta'$. It is therefore a bijection of $(0,\infty)$, and
$T\mu(\theta)=\hat m(\theta'(\theta))$ with $\theta'(\theta)$ increasing. This gives all
claims. (ii) $\mu_1\ge\mu_2$ gives $\Phi_{\mu_1}\le\Phi_{\mu_2}$, so the root for $\mu_1$ is
larger. (iii) combines $T\mu$ nonincreasing with
$(1-\mu(\theta_2))/\theta_2\le(1-\mu(\theta_1))/\theta_1$.
\end{proof}

\begin{theorem}[existence of the equilibrium curve]\label{dh:thm:exist}
There is $\mu\in\mathcal P$ with $T\mu=\mu$,
\begin{equation}\label{dh:bounds}
 \frac{c_q}{1+\theta}\le\mu(\theta)\le\min\Bigl(m^*,\frac{n}{n+1+\theta}\Bigr),
 \qquad c_q:=\frac{n(1-q)}{n+1},
\end{equation}
$\theta/(1-\mu(\theta))$ is strictly increasing, and $\mu(0+)=m^*$.
\end{theorem}
\begin{proof}
Let $\mu_0\equiv m^*$ and $\mu_k=T^k\mu_0$. Since $\Phi_{\mu_0}(m^*,\theta)\ge n$,
$T\mu_0\le\mu_0$, so $(\mu_k)$ is nonincreasing by Lemma~\ref{dh:lem:T}(ii). Let
$\underline\mu(\theta)=c_q/(1+\theta)$. At $m=\underline\mu(\theta)$, with
$\theta'=\theta/(1-m)$ and $m'=\underline\mu(\theta')$, one has
$m/m'=(1+\theta')/(1+\theta)\le1/(1-m)$, and therefore
\[
 \Phi_{\underline\mu}(m,\theta)\le\frac{c_q}{1-c_q}
 +qn\sqrt{m/m'}\le\frac{c_q+qn}{1-c_q}\le n .
\]
So $T\underline\mu\ge\underline\mu$. At $\theta=0$,
$n-m^*/(1-m^*)=q\sqrt{m^*}G(m^*)\le qn$, so $m^*\ge n(1-q)/(1+n(1-q))\ge c_q$. Hence
$\underline\mu\le\mu_0$ and by induction $\underline\mu\le\mu_k$. The pointwise limit $\mu$ of
$\mu_k$ satisfies \eqref{dh:bounds}. By \eqref{dh:lip} the $\mu_k$ are equi-Lipschitz on
compact sets, so the convergence is locally uniform and one may pass to the limit in
\eqref{dh:T}: $T\mu=\mu$. Finally $\mu$ is nonincreasing, so $\mu(0+)$ exists, lies in
$[c_q,m^*]$ and, letting $\theta\downarrow0$ in \eqref{dh:T}, solves the stationary equation
at $\theta=0$. Hence $\mu(0+)=m^*$.
\end{proof}

\paragraph{Uniqueness.}

\begin{definition}
A solution $(m_t)$ of \eqref{dh:E} from $\theta_0$ is \emph{admissible} if $S_t\to0$, that is
$\theta_t\to\infty$.
\end{definition}

Equilibrium paths are admissible (Proposition~\ref{bl:prop:saddle}(1)). For
completeness: if $S_\infty>0$ then $\sum m_t<\infty$ and \eqref{dh:E} gives
$m_{t+1}/m_t=q^2(1+O(m_t+m_{t+1}))$, so $m_t\sim cq^{2t}$ and $\lambda_t\sim c'q^t$; a single
late order $\phi_{t-1}z/(2\lambda_t)$ followed by abstention then has survival-weighted gain
bounded away from zero, while the survival-weighted equilibrium continuation value vanishes.

\begin{theorem}[uniqueness of the path]\label{dh:thm:unique}
For every $\theta_0>0$ there is exactly one admissible solution of \eqref{dh:E}: it is
$m_t=\mu(\theta_{t-1})$ with $\mu$ as in Theorem~\ref{dh:thm:exist}. In particular the fixed
point of $T$ in $\mathcal P$ satisfying \eqref{dh:bounds} is unique.
\end{theorem}
\begin{proof}
\emph{The curve path is admissible:} $\theta_t$ increases, and if it stayed bounded then
$m_t\ge c_q/(1+\theta_{t-1})$ would be bounded below and $\theta_t$ would grow geometrically.

\emph{Uniqueness.} Let $(m_t)$ be admissible and put $\mu_t:=\mu(\theta_{t-1})$,
$\delta_t:=m_t/\mu_t$, $\hat x_t:=\mu_t(1+\theta_{t-1})/(1-\mu_t)$. By
Lemma~\ref{dh:lem:normal} and \eqref{dh:bounds}, $\delta_t\le n/c_q$ and
$m_t,\mu_t\to0$. Let $\hat\theta=\theta_{t-1}/(1-\mu_t)$. Then \eqref{dh:E} for the path and
for the curve give
\begin{equation}\label{dh:ratio}
 G(m_{t+1})=\sigma_t\,\delta_t^{-1/2}\,G(\mu(\hat\theta)),\qquad
 \sigma_t:=\frac{n-\tilde x_t}{n-\hat x_t}.
\end{equation}
Suppose $\delta_t<1$. Then $\tilde x_t<\hat x_t$, so $\sigma_t>1$; also $\theta_t<\hat\theta$, so
$\mu(\hat\theta)\le\mu(\theta_t)=\mu_{t+1}$. Hence $G(m_{t+1})>G(\mu_{t+1})$, that is
$\delta_{t+1}<1$. If $\delta_t>1$ all inequalities reverse and $\delta_{t+1}>1$. If
$\delta_t=1$ then $\delta_{t+1}=1$. So the sign of $\delta_t-1$ is constant.

Suppose it is not zero and put $L_t:=|\log\delta_t|>0$, $e_t:=|1-\delta_t|$. Define
$Q_t:=\delta_t^{1/2}G(\delta_t\mu_t)/G(\mu_t)$, so that
$G(m_{t})/G(\mu_{t})=\delta_t^{-1/2}Q_t$. Differentiating $\log Q$ in $\delta$ shows
$|\log Q_t|\le n\max(\mu_t,m_t)\,e_t$ once $\max(\mu_t,m_t)\le\frac12$. Moreover
$|\tilde x_t-\hat x_t|\ge(1+\theta_{t-1})|\mu_t-m_t|\ge c_q e_t$, so
$\sigma_t\ge1+c_q e_t/n$ if $\delta_t<1$ and $\sigma_t\le1-c_q e_t/n$ if $\delta_t>1$.
Taking logarithms in \eqref{dh:ratio}, and using the monotonicity of $\mu$ and $G$ as above,
gives in both cases, with $c=c_q/n$ and $\eta_t:=\max(\mu_t,m_t)\to0$, for all large $t$,
\[
 L_{t+1}+2n\eta_{t+1}e_{t+1}\ \ge\ L_t+c\,e_t .
\]
(For $\delta_t<1$ use $2\log(1+ce_t)\ge ce_t$, for $\delta_t>1$ use
$-2\log(1-ce_t)\ge 2ce_t$.) Thus $M_t:=L_t+2n\eta_te_t$ satisfies
$M_{t+1}\ge M_t+(c-2n\eta_t)e_t$, so $M_t$ is eventually nondecreasing and positive. Since
$e_t$ is bounded and $\eta_t\to0$, $L_t\ge M_T/2$ for all large $t$, hence $e_t$ is bounded
away from zero and therefore $M_t\to\infty$. This forces $L_t\to\infty$. For $\delta_t>1$ that
contradicts $\delta_t\le n/c_q$. For $\delta_t<1$ it gives $\delta_t\to0$, hence
$\tilde x_t\le\delta_t\hat x_t\le\delta_tn\to0$. Then
\eqref{dh:E} gives $m_{t+1}/m_t\to q^2$, so $\sum m_t<\infty$ and $\theta_t$ stays bounded,
contradicting admissibility. Hence $\delta_t\equiv1$.
\end{proof}

\begin{theorem}[long-run behaviour]\label{dh:thm:long}
Along the equilibrium path $z_t:=m_t(1+\theta_{t-1})\to n(1-q)$. Hence
$\tilde x_t\to n(1-q)$ (so $x_t=z_t/n\to1-q$), $\lambda_t/\lambda_{t+1}\to1$ and $S_t\sim\chi/\bigl(n(1-q)t\bigr)$.
\end{theorem}
\begin{proof}
$z_t\in[c_q,n)$ and $m_t\to0$, so \eqref{dh:E} gives
$z_{t+1}/z_t=q^2n^2(n-z_t+o(1))^{-2}(1+o(1))$. If $z_t>n(1-q)+\epsilon$ for some large $t$, the
ratio exceeds a constant larger than one from then on, impossible since $z_t<n$. If
$z_t<n(1-q)-\epsilon$ for some large $t$, then $z_t\to0$, impossible since $z_t\ge c_q$. So
$z_t\to n(1-q)$. Then $\theta_t-\theta_{t-1}=\theta_{t-1}m_t/(1-m_t)\to n(1-q)$.
\end{proof}

\begin{corollary}[equilibrium]\label{dh:cor:eq}
For all $n\ge2$, $\rho\in(0,1)$, $\Delta>0$ there is exactly one equilibrium in the symmetric
linear Markov class with finite continuation values. It is $r_t=R(\theta_{t-1})$,
$R:=1-\mu$ nondecreasing. Inequalities H1 and H2 hold, H1 with $K_t<\frac12$.
\end{corollary}
\begin{proof}
Necessity: the recursion theorem, admissibility and Theorem~\ref{dh:thm:unique}. Existence: take
the curve path. Theorem~\ref{dh:thm:H}(1) gives H1. By Theorem~\ref{dh:thm:long},
$q\varrho_tw_t^2\to q<1$, so $\tilde A_t=O(t^{-2})$ is well defined, $E_t$ is bounded and
Theorem~\ref{dh:thm:H}(2) gives H2. Since $\lambda_t$ is of order $1/t$, the coefficients
$a_t=\tilde A_t/\lambda_t$ and $k_t$ are bounded, and Proposition~\ref{bl:prop:verify} applies.
\end{proof}

\section{The continuous-time limit in closed form}\label{bl:sec:ct}

Let trading be continuous. Insider \(i\) submits orders at rate
\(x_{i,t}\), the flow is \(dY_t=\sum_ix_{i,t}\,dt+\sigma\,dZ_t\) with
\(Z\) a Brownian motion, \(p_t=\E[v\mid\mathcal F^Y_t]\), and an order
rate \(x_t\) earns \(x_t(v-p_t)\,dt\) while \(t<L\). The class is
\(x_{i,t}=\beta_tz_{i,t}\), \(z_{i,t}=\kappa_ns_i-p_t\), with
\(\beta\) continuous and positive on \([0,\infty)\) and pricing rule
\(dp_t=\lambda_t\,dY_t\), \(0<\lambda_t<\infty\). Admissible deviations
are adapted rates, square integrable on compact intervals, whose
expected discounted gains converge. Put \(S(t)=\E(\tilde v-p_t)^2\),
\(h:=-\dot S\), \(\theta=\chi/S\), \(\phi=1/(1+\theta)\) and
\[
 a_n:=\frac{4(n-1)}{n},\qquad \xi:=\frac{2\chi}{nS}=\frac{2\theta}{n},\qquad
 g_n(\xi):=\xi^{1-a_n}e^{\xi}\,\Gamma(a_n-1,\xi),
\]
where \(\Gamma(\cdot,\cdot)\) is the upper incomplete gamma function. For
\(n=2\), \(a_2=2\) and \(g_2(\xi)=1/\xi\).

\begin{theorem}[closed form]\label{bl:thm:ct}
Let \(n\ge2\) and \(\rho<1\). The continuous-time game has exactly one
equilibrium in the class above. In it
\begin{equation}\label{bl:eq:h}
 h(S)=2\nu\,S\,g_n\!\Bigl(\frac{2\chi}{nS}\Bigr),\qquad
 \lambda=\frac{\sqrt h}{\sigma},\qquad \beta=\frac{\sigma\sqrt h}{nS},
\end{equation}
and, in the time variable \(\tau=\nu t\),
\begin{equation}\label{bl:eq:xi}
 \frac{d\xi}{d\tau}=2\,\xi\,g_n(\xi),\qquad \xi(0)=\xi_0=\frac{2\theta_0}{n},\qquad
 \frac{S(\tau)}{S_0}=\frac{\xi_0}{\xi(\tau)} .
\end{equation}
Per-insider profit and lifetime-weighted error are
\begin{equation}\label{bl:eq:pic}
 \pi_n^c(\rho)=\frac{2\Gmax\sqrt{\kappa_n}}{n}\int_0^\infty e^{-\tau}\sqrt{\frac{\xi_0\,g_n(\xi(\tau))}{\xi(\tau)}}\;d\tau,\qquad
 \frac{\bar V_n^c(\rho)}{\Sigma_0}=(1-\kappa_n)+\kappa_n\int_0^\infty e^{-\tau}\,\frac{\xi_0}{\xi(\tau)}\,d\tau .
\end{equation}
The best response to the equilibrium profile is unique among admissible
strategies. As \(t\to\infty\), \(S(t)\sim\chi/(n\nu t)\). For \(\rho=1\)
and \(n\ge2\) there is no equilibrium in the class.
\end{theorem}

\begin{proof}
\emph{Filtering.} On the path the flow is
\(dY=n\beta(\tilde v-p)\,dt+\sigma\,dZ\), and the Kalman--Bucy filter
gives \(\lambda=n\beta S/\sigma^2\) and \(\dot S=-\lambda^2\sigma^2\).
Hence \(h=\lambda^2\sigma^2\), \(\beta=\sigma\sqrt h/(nS)\) and
\(\lambda\beta=h/(nS)\).

\emph{The deviating insider.} The construction of
Lemma~\ref{bl:lem:state} carries over: with \(p^*\) the hypothetical price,
\(z=\kappa_ns_i-p^*\) and \(d=p^*-p\),
\[
 dz=-\lambda\bigl(n\beta\phi z\,dt+\sigma\,d\hat Z\bigr),\qquad
 \dot d=\lambda\bigl(\beta z-x-(n-1)\beta d\bigr),
\]
where \(\hat Z\) is the innovation Brownian motion of the insider's
filter, and the conditional expected gain rate is \(x(\phi z+d)\).

\emph{Verification function.} Let
\(V(t,z,d)=a(t)z^2+b(t)zd+c(t)d^2+k(t)\) and consider
\(M_t=\int_0^te^{-\nu u}x_u(\phi z_u+d_u)\,du+e^{-\nu t}V(t,z_t,d_t)\).
Its drift is \(e^{-\nu t}\) times
\[
 x(\phi z+d)+\partial_tV-\nu V-\lambda n\beta\phi z\,\partial_zV+\tfrac12\lambda^2\sigma^2\partial_{zz}V
 +\lambda\bigl(\beta z-x-(n-1)\beta d\bigr)\partial_dV .
\]
The drift is affine in the unbounded control \(x\), so it is bounded
above only if \(\lambda\,\partial_dV=\phi z+d\), that is
\[
 b=\frac{\phi}{\lambda},\qquad c=\frac1{2\lambda}.
\]
With this choice the drift is a quadratic form in \((z,d)\) plus a
constant. Its coefficients are
\begin{align}
 d^2:&\quad \dot c-\nu c-(n-1)\beta=-\frac{\mathcal R}{2\lambda},\qquad
 \mathcal R:=\frac{\dot\lambda}{\lambda}+\nu+2(n-1)\lambda\beta,\label{bl:eq:R}\\
 zd:&\quad \dot b-\bigl(\nu+n\lambda\beta\phi\bigr)b+\beta-(n-1)\beta\phi,\label{bl:eq:zd}\\
 z^2:&\quad \dot a-\bigl(\nu+2n\lambda\beta\phi\bigr)a+\phi\beta,\qquad
 1:\quad \dot k-\nu k+\lambda^2\sigma^2a .\label{bl:eq:ak}
\end{align}
On the path \(d\equiv0\), so the quadratic form verifies the profile
exactly when the drift vanishes at \(d=0\) and is nonpositive
elsewhere, that is, when the \(z^2\), constant and \(zd\) coefficients
vanish and \(\mathcal R\ge0\).

\emph{Necessity.} The \(zd\) condition with \(b=\phi/\lambda\) is
necessary for any equilibrium in the class, independently of the
quadratic form. Let \(\eta\) be continuous with compact support and
let the insider use \(x=(\beta+\varepsilon\eta)z\). Then
\(d=-\varepsilon D\) with
\(D_t=\int_0^t\exp\bigl(-\int_s^t(n-1)\lambda\beta\bigr)\lambda_s\eta_sz_s\,ds\),
the payoff is a quadratic polynomial in \(\varepsilon\), and its
derivative at \(\varepsilon=0\) is
\(\E\int_0^\infty e^{-\nu t}\bigl(\eta_t\phi_tz_t^2-\beta_tz_tD_t\bigr)dt\).
Since
\(\E[z_tz_s]=\E z_s^2\,\exp\bigl(-\int_s^tn\lambda\beta\phi\bigr)\)
for \(s\le t\) and \(\E z_s^2=S(s)+\chi>0\), the derivative vanishes
for every \(\eta\) if and only if
\[
 \frac{\phi_s}{\lambda_s}=\int_s^\infty e^{-\nu(t-s)}\beta_t
 \exp\Bigl(-\int_s^t\bigl((n-1)\lambda\beta+n\lambda\beta\phi\bigr)\Bigr)dt
 \qquad\text{for all }s\ge0 .
\]
Differentiating in \(s\) gives \eqref{bl:eq:zd} set to zero with
\(b=\phi/\lambda\). Every equilibrium in the class therefore satisfies
the equation for \(h\) derived next.

\emph{The equation for \(h\).} Use \(\dot\phi/\phi=-h(1-\phi)/S\),
\(\dot\lambda/\lambda=\dot h/(2h)\), \(\lambda\beta=h/(nS)\) and
\(1/\phi=1+\theta\) in \eqref{bl:eq:zd} with \(b=\phi/\lambda\):
\begin{equation}\label{bl:eq:hode}
 \frac{\dot h}{2h}=-\nu-\frac{h}{nS}\Bigl(2(n-1)-\frac{\chi}{S}\Bigr),
 \qquad\text{equivalently}\qquad
 \frac{dh}{dS}=2\nu+\frac{2h}{nS}\Bigl(2(n-1)-\frac{\chi}{S}\Bigr).
\end{equation}
Then \(\mathcal R=h\theta/(nS)\ge0\), with strict inequality when
\(\theta>0\). Equation \eqref{bl:eq:hode} is linear in \(h\) as a function
of \(S\). With the integrating factor
\(m(S)=S^{-a_n}e^{-2\chi/(nS)}\),
\[
 h(S)=\frac{2\nu}{m(S)}\Bigl(K+\int_0^Sm(x)\,dx\Bigr),\qquad
 \int_0^Sm(x)\,dx=\Bigl(\frac{2\chi}n\Bigr)^{1-a_n}\Gamma\Bigl(a_n-1,\frac{2\chi}{nS}\Bigr).
\]
\emph{Selection of \(K\).} If \(K>0\), then
\(h\ge2\nu K\,S^{a_n}e^{2\chi/(nS)}\), and \(\dot S=-h\) drives \(S\) to
zero in finite time with \(\lambda\to\infty\), which is outside the
class. If \(K<0\), \(h\) vanishes at some \(S_*>0\) with
\(dh/dS=2\nu\) there, so \(S(t)-S_*\) and \(h(t)\) decay like
\(e^{-2\nu t}\), \(\lambda_t\) decays like \(e^{-\nu t}\) and
\(\phi_t\to\phi_*>0\). The on-path continuation value at time \(U\)
tends to zero in expectation, while replacing the order on
\([U,U+\delta]\) by the constant rate \(\phi_Uz/(\lambda_U\delta)\) and
abstaining afterwards earns, as \(\delta\downarrow0\),
\((\phi_Uz)^2/(2\lambda_U)\), which grows like \(e^{\nu U}\). This is a
profitable deviation. Hence \(K=0\), which is \eqref{bl:eq:h}. Then
\(\xi=2\chi/(nS)\) satisfies
\(\dot\xi=\xi h/S=2\nu\xi g_n(\xi)\), which is \eqref{bl:eq:xi}.

\emph{Sufficiency.} Let \(K=0\) and define \(a\) and \(k\) as the
bounded solutions of \eqref{bl:eq:ak},
\(a(t)=\int_t^\infty\exp\bigl(-\int_t^u(\nu+2n\lambda\beta\phi)\bigr)\phi_u\beta_u\,du\)
and \(k(t)=\int_t^\infty e^{-\nu(u-t)}\lambda_u^2\sigma^2a(u)\,du\). Both
are nonnegative and bounded, because \(\beta\) is bounded: it is
continuous and, by the expansion
\(g_n(\xi)=\xi^{-1}(1+O(\xi^{-1}))\) at infinity,
\(\beta^2=\sigma^2h/(n^2S^2)\to\sigma^2\nu/(n\chi)\). Put
\(D:=a-\phi^2/(2\lambda)\). From \eqref{bl:eq:zd} and \eqref{bl:eq:ak},
\[
 \dot D=\bigl(\nu+2n\lambda\beta\phi\bigr)D-\tfrac12\beta\phi(1-\phi),
\]
and \(D\) is bounded, so
\(D(t)=\int_t^\infty\exp\bigl(-\int_t^u(\nu+2n\lambda\beta\phi)\bigr)\tfrac12\beta_u\phi_u(1-\phi_u)\,du\ge0\).
Therefore \(4ac\ge b^2\) and \(V\ge k\ge0\). For an admissible deviation
the stochastic integral in \(M\) is a martingale on compact intervals
and the drift is \(-e^{-\nu t}\mathcal R\,d^2/(2\lambda)\le0\), so
\[
 \E\int_0^Ue^{-\nu t}x_t(\tilde v-p_t)\,dt\ \le\ V(0,z_0,0)-e^{-\nu U}\E V(U,z_U,d_U)\ \le\ V(0,z_0,0).
\]
On the path \(d\equiv0\), the drift vanishes, and
\(e^{-\nu U}\E V(U,z_U,0)\to0\) because \(a\) and \(k\) are bounded.
Hence the profile is optimal. Equality requires
\(\int e^{-\nu t}\mathcal R\,d^2/\lambda=0\), that is \(d\equiv0\), since
\(\mathcal R>0\); this gives uniqueness of the best response.

\emph{Profits, error, rate.} The aggregate expected gain rate on the
path is \(n\beta\,\E[z_iw]=n\beta S=\sigma\sqrt h\). With
\(h=2\nu S_0\xi_0g_n(\xi)/\xi\) this gives \eqref{bl:eq:pic}. Since
\(\Gamma(a-1,\xi)=\xi^{a-2}e^{-\xi}(1+(a-2)\xi^{-1}+O(\xi^{-2}))\),
\(\dot\xi\to2\nu\) and \(S\sim\chi/(n\nu t)\).

\emph{Nonexistence at \(\rho=1\).} With \(\chi=0\) and \(n\ge2\),
\(m(S)=S^{-a_n}\) with \(a_n\ge2\) is not integrable at zero, and every
solution of \eqref{bl:eq:hode} is
\(h=2\nu\bigl(K'S^{a_n}-S/(a_n-1)\bigr)\). Positivity requires
\(K'>0\), and then \(h\) vanishes at a positive \(S_*\); this is the
case excluded above.
\end{proof}

\begin{corollary}[duopoly]\label{bl:cor:duopoly}
For \(n=2\) and \(\rho<1\), with \(\theta_0=(1-\rho)/(1+\rho)\) and
\(\kappa_2=2\rho/(1+\rho)\),
\[
 S(t)=\frac{S_0}{1+2\nu t/\theta_0},\qquad
 \beta=\sigma\sqrt{\frac{\nu}{2\chi}}\ \text{ constant},\qquad
 \lambda_t=\frac{S(t)}{\sigma}\sqrt{\frac{2\nu}{\chi}},
\]
\[
 \pi_2^c(\rho)=\tfrac12\,\Gmax\,\sqrt{\kappa_2\theta_0}\;e^{\theta_0/2}E_1\!\bigl(\tfrac{\theta_0}2\bigr),\qquad
 \frac{\bar V_2^c(\rho)}{\Sigma_0}=(1-\kappa_2)+\kappa_2\,\tfrac{\theta_0}2\,e^{\theta_0/2}E_1\!\bigl(\tfrac{\theta_0}2\bigr),
\]
where \(E_1\) is the exponential integral. As \(\rho\uparrow1\),
\[
 \pi_2^c(\rho)=\tfrac12\Gmax\sqrt{\theta_0}\,\bigl(\ln\tfrac2{\theta_0}-\gamma_{\mathrm E}+o(1)\bigr)\to0,\qquad
 \frac{\bar V_2^c(\rho)}{\Sigma_0}=O\bigl(\theta_0\ln\tfrac1{\theta_0}\bigr)\to0 .
\]
\end{corollary}
\begin{proof}
\(g_2(\xi)=1/\xi\) and \(\xi=\theta\) give \(\dot\theta=2\nu\), hence
\(S\) and \(h=2\nu S^2/\chi\). The integrals in \eqref{bl:eq:pic} are
\(\int_0^\infty e^{-\tau}(\theta_0+2\tau)^{-1}d\tau=\tfrac12e^{\theta_0/2}E_1(\theta_0/2)\).
The expansion is \(E_1(x)=-\ln x-\gamma_{\mathrm E}+O(x)\).
\end{proof}

\begin{proposition}[the window is never empty]\label{bl:prop:window}
For every \(\rho\in(0,1)\),
\[
 \pi_2^c(\rho)<\frac{\pi_1^c(\rho)}{\sqrt{2(1+\rho)}}<0.7072\,\pi_1^c(\rho),
\]
where \(\pi_1^c(\rho)=\sqrt\rho\,\Gmax\) is the monopoly profit.
\end{proposition}
\begin{proof}
A single insider has \(\tilde v=\rho s_1\) with variance
\(\rho\Sigma_0\) and no idiosyncratic component, so the baseline
monopoly applies with prior variance \(\rho\Sigma_0\). By
Corollary~\ref{bl:cor:duopoly},
\(\pi_2^c/\pi_1^c=\tfrac12\sqrt{2/(1+\rho)}\,\sqrt{2x}\,e^xE_1(x)\) with
\(x=\theta_0/2\in(0,\tfrac12)\). By the Cauchy--Schwarz inequality on
\((x,\infty)\),
\[
 E_1(x)=\int_x^\infty\frac{e^{-s}}{s}\,ds
 <\Bigl(\int_x^\infty e^{-2s}\,ds\Bigr)^{1/2}\Bigl(\int_x^\infty\frac{ds}{s^2}\Bigr)^{1/2}
 =\frac{e^{-x}}{\sqrt{2x}},
\]
strictly because \(e^{-s}\) is not a multiple of \(1/s\). Hence
\(\sqrt{2x}\,e^xE_1(x)<1\) and
\(\pi_2^c/\pi_1^c<\tfrac12\sqrt{2/(1+\rho)}=1/\sqrt{2(1+\rho)}<1/\sqrt2\).
\end{proof}

The same inequality for general \(n\) is the cartel bound of
Corollary~\ref{rd:cor:bound}. The bound is not sharp: numerically the
supremum of \(\pi_2^c/\pi_1^c\) is \(0.652596\)
(Section~\ref{bl:sec:numerics}).

\begin{proposition}[fast revelation for \(n\ge3\)]\label{bl:prop:n3}
Let \(n\ge3\), so that \(a_n>2\). Let \(\xi_*\) be the solution of
\(d\xi/d\tau=2\xi g_n(\xi)\) with \(\xi_*(0)=0\), which exists and
satisfies \(\xi_*(\tau)^{a_n-1}\sim2\Gamma(a_n)\tau\) at zero. As
\(\rho\uparrow1\),
\[
 \pi_n^c(\rho)\sim\frac{2\Gmax}{n}\,I_n\,\sqrt{\xi_0},\qquad
 \frac{\bar V_n^c(\rho)}{\Sigma_0}-(1-\kappa_n)\sim J_n\,\xi_0,\qquad
 \xi_0=\frac{2(n-1)(1-\rho)}{n\,(1+(n-1)\rho)},
\]
with \(I_n=\int_0^\infty e^{-\tau}\sqrt{g_n(\xi_*)/\xi_*}\,d\tau\) and
\(J_n=\int_0^\infty e^{-\tau}\xi_*^{-1}d\tau\), both finite.
\end{proposition}
\begin{proof}
For \(\xi\downarrow0\), \(g_n(\xi)\sim\Gamma(a_n-1)\xi^{1-a_n}\), so
\(d(\xi^{a_n-1})/d\tau\to2\Gamma(a_n)\) and the solution started at
\(\xi_0\) converges to \(\xi_*\) locally uniformly on \((0,\infty)\) as
\(\xi_0\downarrow0\), monotonically from above. Near \(\tau=0\) the
integrands behave like \(\tau^{-a_n/(2(a_n-1))}\) and
\(\tau^{-1/(a_n-1)}\), which are integrable exactly when \(a_n>2\);
dominated convergence gives the limits.
\end{proof}

The profit integral in \eqref{bl:eq:pic} has a closed form in incomplete
gamma functions for every \(n\ge2\) (Theorem~\ref{rd:thm:closed}), and
\(I_n=2^{\,b_n-1}\Gamma(b_n)/\sqrt{\Gamma(2b_n+1)}\) with \(b_n=1-2/n\)
(Corollary~\ref{rd:cor:bound}).

The economics of the limit is the following. At \(\rho=1\) the insiders
race, and the race has no continuous-time limit because nothing stops
it. For \(\rho<1\) the race stops by itself: once the common part of
the signals has been traded, each insider's remaining state is mostly
his own error, and trading on it against rivals who hold the opposite
error is costly. The common gap is then released at the slow rate
\(\chi/(n\nu t)\). For \(\rho\) near one the first phase is almost
instantaneous and removes all but a fraction of order \(1-\rho\) of the
variance.

\subsection{Convergence of the discrete equilibria}\label{dh:sec:limit}

In units of time with $\nu=1$ (so $q=e^{-\Delta}$ and $\tau=t$), let
$\Delta\downarrow0$, write $\mu_\Delta$ for the curve and
$u_\Delta:=\mu_\Delta/\Delta$. For $n\ge2$ let $a_n=4(n-1)/n$ and
$g_n(\xi)=\xi^{1-a_n}e^{\xi}\Gamma(a_n-1,\xi)$.

\begin{theorem}[convergence of the curve]\label{dh:thm:limit}
For every $a>0$, $u_\Delta(\theta)\to u_0(\theta):=2g_n(2\theta/n)$ uniformly on $[a,\infty)$.
\end{theorem}
\begin{proof}
Orbits below are $\theta_{k+1}=\theta_k/(1-m_k)$, $m_k=\mu(\theta_k)$; they satisfy
$m_{k+1}\le m_k$ and, by \eqref{dh:E},
\begin{equation}\label{dh:mm}
 \frac{m_{k+1}}{m_k}=\frac{q^2(1-m_{k+1})(n-(n-1)m_{k+1})^2}{(n-\tilde x_k)^2}.
\end{equation}

\emph{Step 1: $\mu_\Delta\to0$ uniformly on $[a,\infty)$.} By \eqref{dh:lip} and
\eqref{dh:bounds} every sequence $\Delta\to0$ has a subsequence with $\mu_\Delta\to\mu^0$
locally uniformly, $\mu^0$ nonincreasing and $\le n/(n+1+\theta)$. Suppose
$\mu^0(\theta_0)>0$. The limit of the orbit from $\theta_0$ is an orbit for $\mu^0$ satisfying
\eqref{dh:mm} with $q=1$, all $m_k>0$ (because $G(m_{k+1})\le n/\sqrt{m_k}$ in the limit). $m_k$
is nonincreasing. If $\lim m_k>0$ then $\theta_k\to\infty$ and $m_k\le n/(1+\theta_k)\to0$, a
contradiction; so $m_k\to0$. By \eqref{dh:mm}, $m_{k+1}\ge m_k(1-3m_{k+1})$, so
$\sum m_k<\infty$ would keep $m_k$ away from zero. Hence $\sum m_k=\infty$ and
$\theta_k\to\infty$. But $m_{k+1}\le m_k$ in \eqref{dh:mm} gives
$1-\tilde x_k/n\ge(1-3m_{k+1})^{1/2}\ge1-3m_{k+1}$ for large $k$, so $\tilde x_k\le3nm_{k+1}\le3nm_k$ and
$1+\theta_k\le3n$, a contradiction. So $\mu^0=0$. Monotonicity gives uniformity on
$[a,\infty)$.

\emph{Step 2: $u_\Delta$ is bounded on $[a,\infty)$.} Take $\Delta\le1$ so small that
$\mu_\Delta\le\frac16$ on $[a,\infty)$. From $m'\le m$ and \eqref{dh:mm},
$1-\tilde x/n\ge q(1-3m')$, so $\tilde x/n\le\Delta+3m$, and $\tilde x\ge m(1+\theta)$ gives
\begin{equation}\label{dh:tail}
 \mu_\Delta(\theta)\,(1+\theta-3n)\le n\Delta .
\end{equation}
In particular $u_\Delta\le n$ on $[3n,\infty)$. For $\theta_0\in[a,3n)$ follow the orbit to the
first $N$ with $\theta_N\ge3n$; then $\theta_N\le4n$ and $m_N\le n\Delta$. By \eqref{dh:mm},
$m_{k+1}/m_k\ge q^2(1-3m_{k+1})$, so
$\log m_0\le\log m_N+2N\Delta+6\sum_{k<N}m_k$. Here
$\sum_{k<N}m_k\le\log(\theta_N/\theta_0)$, and $Nm_N\le\sum_{k<N}m_k$ with
$m_N\ge c_q/(1+\theta_N)\ge n\Delta/\bigl(2(n+1)(1+4n)\bigr)$. So $N\Delta$ is bounded and
$m_0\le C_a\Delta$.

\emph{Step 3: compactness and the limit equation.} Let $a\le\theta<\theta^+\le b$ and follow the
orbit from $\theta$ to the first $\theta_N\ge\theta^+$. As in step 2, and now with
$m_N\ge c_b\Delta$,
\[
 0\le\log u_\Delta(\theta)-\log u_\Delta(\theta^+)\le 2N\Delta+6\sum_{k<N}m_k
 \le C\log\frac{\theta_N}{\theta}\le C\Bigl(\log\frac{\theta^+}{\theta}+o(1)\Bigr).
\]
With $u_\Delta\ge c/(1+\theta)$ from \eqref{dh:bounds} and step 2, every sequence $\Delta\to0$
has a subsequence with $u_\Delta\to u^0$ uniformly on compact sets, $u^0$ positive, continuous,
nonincreasing. Now all $m=O(\Delta)$, so \eqref{dh:mm} gives $m_{k+1}-m_k=O(\Delta^2)$ and
\[
 \log\frac{m_{k+1}}{m_k}=-2\Delta+\frac{m_k}{n}\,(2\theta_k+4-3n)+O(\Delta^2),\qquad
 \theta_{k+1}-\theta_k=\theta_km_k+O(\Delta^2).
\]
Substituting $\Delta=(\theta_{k+1}-\theta_k)/(\theta_ku_\Delta(\theta_k))+O(\Delta^2)$, summing
over the $O(1/\Delta)$ steps between two points and passing to the Riemann integral,
\[
 \log\frac{u^0(\theta_2)}{u^0(\theta_1)}=\int_{\theta_1}^{\theta_2}
 \Bigl(-\frac{2}{\theta u^0}+\frac{2\theta+4-3n}{n\theta}\Bigr)d\theta .
\]
Hence $u^0\in C^1$ and
\begin{equation}\label{dh:ode}
 (u^0)'=-\frac2\theta+\frac{2\theta+4-3n}{n\theta}\,u^0 .
\end{equation}

\emph{Step 4: selection.} With $I(\theta)=\theta^{(3n-4)/n}e^{-2\theta/n}$, \eqref{dh:ode} is
$(u^0I)'=-2I/\theta$. A nonincreasing positive $u^0$ is bounded at infinity, so $u^0I\to0$ and
\[
 u^0(\theta)=\frac{2}{I(\theta)}\int_\theta^\infty\frac{I(s)}{s}\,ds=2g_n(2\theta/n).
\]
The limit does not depend on the subsequence. Uniformity up to infinity follows from
\eqref{dh:tail}.
\end{proof}

\begin{corollary}[convergence of the equilibrium]\label{dh:cor:limit}
Fix $\rho<1$ and set $t=\lfloor\tau/\Delta\rfloor$. As $\Delta\downarrow0$,
$S_t\to S(\tau)$ uniformly in $\tau\ge0$ on compact sets, where $S=\chi/\theta$ and
$\dot\theta=2\theta\,g_n(2\theta/n)$; for $\tau>0$, $\lambda_t\to\sqrt{h}/\sigma$ and
$\beta_t/\Delta\to\sigma\sqrt h/(nS)$ with $h=2S\,g_n(2\chi/(nS))$; and
\[
 \pi_n(\rho,\Delta)\to\pi_n^c(\rho),\qquad \bar V_n(\rho,\Delta)\to\bar V_n^c(\rho).
\]
The limit is the unique continuous-time equilibrium of Theorem~\ref{bl:thm:ct}.
\end{corollary}
\begin{proof}
$\theta_{k+1}-\theta_k=\theta_km_k/(1-m_k)=\Delta\,\theta_ku_\Delta(\theta_k)/(1-m_k)$ is the
Euler scheme of $\dot\theta=\theta u_0(\theta)$ with uniformly vanishing error, by
Theorem~\ref{dh:thm:limit} and \eqref{dh:tail}. With $s^2=\sigma^2\Delta$,
\[
 \pi_n=\frac{\sigma}{n}\,\Delta\sum_{t\ge1}q^t\sqrt{r_t\,u_\Delta(\theta_{t-1})\,S_{t-1}},\qquad
 \lambda_t^2=r_t\,u_\Delta(\theta_{t-1})\,S_{t-1}/\sigma^2 .
\]
$u_\Delta(\theta_{t-1})\le u_\Delta(\theta_0)\le C$ and $S_{t-1}\le S_0$, so dominated
convergence gives the profit; the error functional is treated in the same way. The formulas
coincide with Theorem~\ref{bl:thm:ct} after $\xi=2\theta/n$.
\end{proof}

\begin{corollary}[continuity at $\rho=1$ for fixed $\Delta$]\label{dh:cor:rho}
As $\rho\uparrow1$, $r_t\to r_n^*(q)$ for every $t$,
$\pi_n(\rho,\Delta)\to\pi_n(1,\Delta)$ and $\bar V_n(\rho,\Delta)\to\bar V_n(1,\Delta)$.
\end{corollary}
\begin{proof}
$\theta_0\to0$, and by induction $\theta_t\to0$ because $\mu\le m^*<1$. By $\mu(0+)=m^*$,
$r_t\to 1-m^*$. The terms of the two series are bounded by a constant times $q^t$.
\end{proof}

\section{Order of limits}\label{bl:sec:limits}

The parameter space has two small quantities, the signal dispersion
\(1-\rho\) and the auction interval \(\Delta\). The baseline law lives
on the edge \(\rho=1\). The closed form of Section~\ref{bl:sec:ct} lives on
the edge \(\Delta=0\), understood as the continuous-time game.

\begin{theorem}[the two edges]\label{bl:thm:edges}
Fix \(\nu,\sigma,\Sigma_0\) and \(n\ge2\).
\begin{enumerate}
\item \emph{Monopoly.} For \(n=1\) and all \(\rho\in(0,1]\),
 \(\Delta>0\): \(\pi_1(\rho,\Delta)=\sqrt\rho\,\pi_1(1,\Delta)\) and
 \(\bar V_1(\rho,\Delta)/\Sigma_0=(1-\rho)+\rho f_1(q)\). Both are
 jointly continuous, and
 \(\bar V_1/\Sigma_0\to1-\tfrac23\rho\) as \(\Delta\downarrow0\).
\item \emph{Edge \(\rho=1\).}
 \(\pi_n(1,\Delta)=\Theta(\sqrt\Delta)\) and
 \(f_n=\Theta(\Delta)\) as \(\Delta\downarrow0\).
\item \emph{Edge \(\Delta=0\).} \(\pi_n^c(\rho)>0\) and
 \(\bar V_n^c(\rho)/\Sigma_0-(1-\kappa_n)>0\) for every \(\rho<1\), and
 both tend to \(0\) as \(\rho\uparrow1\), at rates
 \(\sqrt{1-\rho}\) and \(1-\rho\) for \(n\ge3\) and with an additional
 factor \(\ln\tfrac1{1-\rho}\) for \(n=2\).
\item \emph{Corner.} The iterated limits of the rent agree:
 \(\lim_{\rho\uparrow1}\pi_n^c(\rho)=0=\lim_{\Delta\downarrow0}\pi_n(1,\Delta)\).
 The rates do not: on the edge \(\Delta=0\) the rent at fixed
 \(\rho<1\) is positive, and so is the tradable error with \(n\ge2\)
 insiders, whereas on the edge \(\rho=1\) both vanish with
 \(\Delta\). The discrete values at fixed
 \(\rho<1\) converge to those of the edge \(\Delta=0\)
 (Corollary~\ref{dh:cor:limit}).
\end{enumerate}
\end{theorem}
\begin{proof}
(1) is the baseline monopoly with prior variance \(\rho\Sigma_0\), by
Lemma~\ref{bl:lem:tradable}. (2) is the baseline expansion. (3) and (4)
follow from Corollary~\ref{bl:cor:duopoly} and Proposition~\ref{bl:prop:n3}.
\end{proof}

The interior of the parameter space is covered by the recursion
\eqref{bl:eq:rec}. Its two edges are approached continuously: by
Corollary~\ref{dh:cor:limit} as \(\Delta\downarrow0\) at fixed
\(\rho<1\), and by Corollary~\ref{dh:cor:rho} as \(\rho\uparrow1\) at
fixed \(\Delta\). On the edge \(\Delta=0\) rent descent is a theorem:
\(\sqrt{n+1}\,\pi_{n+1}^c(\rho)<\sqrt n\,\pi_n^c(\rho)\) for all \(n\ge1\)
and \(\rho\in(0,1)\) (Theorem~\ref{rd:thm:descent}), and descent of the
discrete values follows for all sufficiently small \(\Delta\) at fixed
\(\rho\) and fixed pool size (Corollary~\ref{rd:cor:cons}). Two
properties of the interior are numerical.

\begin{numresult}[interior]\label{bl:num:interior}
On the grid of Section~\ref{bl:sec:numerics}:
(a) \(\pi_n(\rho,\Delta)>\pi_{n+1}(\rho,\Delta)\) at every grid point;
(b) near the corner the crossover between the two regimes is governed
by the ratio \((1-\rho)/(\nu\Delta)\).
\end{numresult}

\begin{corollary}[what survives of the one-insider law]\label{bl:cor:law}
Consider observable entry at cost \(k\) from a pool of \(N\ge2\), with
pure or sequential entry. For \(\rho<1\) the limit
\(\lim_{\Delta\downarrow0}\) is the value in the continuous-time game of
Theorem~\ref{bl:thm:ct} (Corollary~\ref{dh:cor:limit}), and
\(\lim_{\rho\uparrow1}\) at fixed \(\Delta>0\) is the value at
\(\rho=1\) (Corollary~\ref{dh:cor:rho}). Mixed-strategy entry is
excluded.
\begin{enumerate}
\item \emph{Window.} At fixed \(\rho<1\) the one-insider equilibrium
 obtains if and only if
 \[
  \pi_2^c(\rho)<k<\sqrt\rho\,\Gmax .
 \]
 The window is nonempty for every \(\rho\), and its lower edge is
 strictly positive. The baseline statement that every cost
 \(0<k<\Gmax\) lies in the window for all small \(\Delta\) is false for
 every \(\rho<1\): it fails for \(k\le\pi_2^c(\rho)\).
\item \emph{Fixed cost: robust.} For every fixed
 \(0<k<\Gmax\) there is \(\bar\rho(k)<1\) such that the window holds on
 the edge \(\Delta=0\) for all \(\rho\in(\bar\rho(k),1)\), and there
 \[
  \frac{\bar V}{\Sigma_0}=1-\tfrac23\rho\ \xrightarrow[\rho\uparrow1]{}\ \tfrac13 .
 \]
 Thus
 \(\lim_{\rho\uparrow1}\lim_{\Delta\downarrow0}\bar V/\Sigma_0=\lim_{\Delta\downarrow0}\lim_{\rho\uparrow1}\bar V/\Sigma_0=\tfrac13\)
 at fixed \(k\). For small \(k\),
 \(1-\bar\rho(k)\) is of order \((k/\Gmax)^2\) up to a logarithmic
 factor.
\item \emph{Zero-cost corner: not robust.} For \(\rho<1\),
 \(\lim_{k\downarrow0}\lim_{\Delta\downarrow0}\bar V/\Sigma_0=\bar V_N^c(\rho)/\Sigma_0\),
 because all \(N\) enter once \(k<\pi_N^c(\rho)\). Hence
 \[
  \lim_{\rho\uparrow1}\ \lim_{k\downarrow0}\ \lim_{\Delta\downarrow0}\frac{\bar V}{\Sigma_0}=0
  \qquad\text{while}\qquad
  \lim_{k\downarrow0}\ \lim_{\Delta\downarrow0}\ \lim_{\rho\uparrow1}\frac{\bar V}{\Sigma_0}=\frac13 .
 \]
 The value \(\tfrac13\) of the iterated limit in which trading becomes
 continuous first and the cost vanishes second is a property of the
 knife edge \(\rho=1\).
\end{enumerate}
\end{corollary}
\begin{proof}
(1) The pure and sequential entry analysis uses only rent descent,
\(\pi_n^c(\rho)>\pi_{n+1}^c(\rho)\) for all \(n\ge1\), which is
Theorem~\ref{rd:thm:descent}; \(\pi_2^c>0\) by Theorem~\ref{bl:thm:ct}
and \(\pi_2^c<\pi_1^c\) by Proposition~\ref{bl:prop:window}. (2) \(\pi_2^c(\rho)\to0\) and
\(\sqrt\rho\,\Gmax\to\Gmax\); the error is
Theorem~\ref{bl:thm:edges}(1); the order of \(1-\bar\rho\) is the
inversion of Corollary~\ref{bl:cor:duopoly}. (3) By descent the entry
count is \(N\) for \(k<\pi_N^c(\rho)\), and
\(\bar V_N^c(\rho)/\Sigma_0\to0\) by Theorem~\ref{bl:thm:edges}(3); at
\(\rho=1\) the baseline gives \(\tfrac13\).
\end{proof}

\begin{remark}[reading]\label{bl:rem:reading}
For a given research cost, a
small amount of signal dispersion does not admit a second insider, and
the residual error moves continuously from \(\tfrac13\) to
\(1-\tfrac23\rho\). What dispersion changes is the scale of the cost
below which the monopoly breaks: with identical signals that scale is
\(\sqrt\Delta\) and vanishes with the clock, and with dispersed signals
it is \(\sqrt{1-\rho}\) up to a logarithm and does not. Speeding up the
exchange protects the monopoly only down to costs of that order.
A second difference is informational: with dispersed signals a second
entrant brings new information, \(\kappa_2>\kappa_1\), so the comparison
of errors across entry counts includes the unlearnable part
\(1-\kappa_n\) as well as the trading part.
\end{remark}

\section{Nonlinear strategies}\label{bl:sec:nonlinear}

\subsection{Deviations}

\begin{proposition}[no profitable nonlinear deviation]\label{bl:prop:nodev}
In the baseline equilibrium (\(\rho=1\)), in the continuous-time
equilibrium of Theorem~\ref{bl:thm:ct}, and in every discrete equilibrium
that satisfies \eqref{bl:eq:H}, the best response of an insider to the
linear profile and the linear pricing rule is the linear rule, among all
admissible strategies: adapted, path-dependent, randomized or nonlinear.
For \(\rho<1\) it is unique. In discrete time with \(\rho<1\) the
conditions \eqref{bl:eq:H} hold by Theorem~\ref{dh:thm:H}, so the
statement applies to the equilibrium of Corollary~\ref{dh:cor:eq}.
\end{proposition}
\begin{proof}
This is Proposition~\ref{bl:prop:verify} and the sufficiency part of
Theorem~\ref{bl:thm:ct}; at \(\rho=1\) it is the baseline verification
argument. The reason is structural. Against a linear pricing rule and
linear rivals the insider controls a linear Gaussian system with a
quadratic objective, and by Lemma~\ref{bl:lem:state} his beliefs depend on
his past orders only through the displacement \(d\).
\end{proof}

The linear class is therefore closed under best responses, and the open
question is not whether a nonlinear deviation pays but whether other
equilibria exist, in which the pricing rule itself is nonlinear.

\subsection{First-order rigidity of the one-shot game}

Consider a single auction with \(n\ge1\) insiders who know
\(v\sim\mathcal N(0,1)\), noise \(u\sim\mathcal N(0,1)\), and a
symmetric pure strategy \(X:\mathbb R\to\mathbb R\). Units are chosen so
that both variances are one. The market maker sets
\(P_X(y)=\E[v\mid nX(v)+u=y]\). An insider who faces rivals using \(X\)
maximizes \(\E_u[(v-P_X(x+(n-1)X(v)+u))x]\). The price \(P_X\) is \(C^\infty\) and of linear growth for every Borel
\(X\) (Lemma~\ref{nu:lem:bayes-smooth}), and every symmetric pure
equilibrium with \(\E_u|P_X'(nX(v)+u)|<\infty\) satisfies
\begin{equation}\label{bl:eq:Eop}
 \mathcal E(X)(v):=v-\E_uP_X\bigl(nX(v)+u\bigr)-X(v)\,\E_uP_X'\bigl(nX(v)+u\bigr)=0 .
\end{equation}
The linear equilibrium is \(X^*(v)=\beta v\), \(P(y)=\lambda y\) with
\(\beta=n^{-1/2}\) and \(\lambda=\sqrt n/(n+1)\). This game is the first
auction of the dynamic model when continuation is ignored, and the whole
model in the limit \(q\downarrow0\).

\begin{theorem}[rigidity]\label{bl:thm:rigid}
Let \(g\) be a polynomial and \(X_\varepsilon=\beta v+\varepsilon g\).
Then
\[
 \frac{d}{d\varepsilon}\mathcal E(X_\varepsilon)\Big|_{\varepsilon=0}=-(n+1)\lambda\,(g-Mg),
\]
where \(M\) is a linear operator on polynomials that maps polynomials of
degree at most \(k\) to polynomials of degree at most \(k\), and acts on
the leading coefficient of degree \(k\) by multiplication with
\begin{equation}\label{bl:eq:mu}
 \mu_k=\Bigl(\frac n{n+1}\Bigr)^{k-1}\,\frac{n^2-k^2}{(n+1)^2},\qquad k=0,1,2,\dots
\end{equation}
For all \(n\ge1\) and \(k\ge0\), \(\mu_k\le\tfrac n{n+1}<1\). Hence
\(g-Mg=0\) has only the solution \(g=0\) among polynomials, and there is
no family of symmetric equilibria
\(X_\varepsilon=\beta v+\varepsilon g+o(\varepsilon)\) with a nonzero
polynomial \(g\) of any degree along which \(\mathcal E\) is
differentiable at \(\varepsilon=0\) with the derivative above. In particular a quadratic or cubic term
in the price function cannot be sustained to first order.
\end{theorem}

\begin{proof}
\emph{Price response.} The posterior of \(v\) given \(y\) at
\(\varepsilon=0\) is \(\mathcal N(\lambda y,\varsigma^2)\) with
\(\varsigma^2=1-n\beta\lambda=1/(n+1)\). Differentiating Bayes' rule,
the likelihood \(\varphi(y-n\beta v-n\varepsilon g(v))\) has
\(\varepsilon\)-derivative \(n g(v)(y-n\beta v)\) times itself, so
\(P_{X_\varepsilon}(y)=\lambda y+\varepsilon\psi(y)+o(\varepsilon)\) with
\[
 \psi(y)=n\,\E\bigl[(v-\lambda y)\,g(v)\,(y-n\beta v)\mid y\bigr]
 =n\,\E\Bigl[\zeta\Bigl(\frac{y}{n+1}-n\beta\zeta\Bigr)g(\lambda y+\zeta)\Bigr],\qquad\zeta\sim\mathcal N(0,\varsigma^2).
\]
Stein's identity \(\E[\zeta f(\zeta)]=\varsigma^2\E f'(\zeta)\), applied
once and twice, gives
\begin{equation}\label{bl:eq:psi}
 \psi(y)=\frac{n}{(n+1)^2}\,y\,\E g'(\lambda y+\zeta)-\frac{n^2\beta}{n+1}\,\E g(\lambda y+\zeta)-\frac{n^2\beta}{(n+1)^2}\,\E g''(\lambda y+\zeta).
\end{equation}
If \(g\) has degree \(k\) with leading coefficient one, \(\psi\) has
degree at most \(k\) and the coefficient of \(y^k\) is
\[
 c_k=\frac{n}{(n+1)^2}k\lambda^{k-1}-\frac{n^2\beta}{n+1}\lambda^k
 =\lambda^{k-1}\,\frac{n\,(k-n)}{(n+1)^2},
\]
using \(n\beta\lambda=n/(n+1)\).

\emph{Linearized equilibrium condition.} Differentiating
\eqref{bl:eq:Eop} at \(\varepsilon=0\),
\[
 \frac{d}{d\varepsilon}\mathcal E=-(n+1)\lambda\,g(v)-\E_u\psi(n\beta v+u)-\beta v\,\E_u\psi'(n\beta v+u),
\]
so that
\(Mg(v)=-\bigl[\E_u\psi(n\beta v+u)+\beta v\,\E_u\psi'(n\beta v+u)\bigr]/((n+1)\lambda)\).
Gaussian averaging preserves degree and leading coefficients, so
\(Mg\) has degree at most \(k\) and its coefficient of \(v^k\) is
\[
 \mu_k=-\frac{c_k\bigl[(n\beta)^k+k\beta(n\beta)^{k-1}\bigr]}{(n+1)\lambda}
 =-\frac{\lambda^{k-2}(n\beta)^{k-1}\beta\,n\,(k-n)(k+n)}{(n+1)^3}.
\]
With \((n\beta\lambda)^{k-2}=(n/(n+1))^{k-2}\) and
\(n\beta\cdot\beta\cdot n=n\) this is \eqref{bl:eq:mu}.

\emph{Spectrum.} In the monomial basis \(M\) is triangular with
diagonal \((\mu_k)\). For \(k\ge n\), \(\mu_k\le0\). For
\(1\le k<n\), \(0<\mu_k\le n^2/(n+1)^2\). For \(k=0\),
\(\mu_0=n/(n+1)\). Hence \(1-\mu_k\ge1/(n+1)\) for all \(k\), the
restriction of \(I-M\) to polynomials of degree at most \(K\) is
invertible for every \(K\), and \(g=Mg\) forces \(g=0\). If
\(X_\varepsilon\) were equilibria, \(\mathcal E(X_\varepsilon)=0\) for
all \(\varepsilon\) would give \(g=Mg\).
\end{proof}

\begin{remark}[scope of the rigidity theorem]\label{bl:rem:rigid}
The theorem is local, first order, static and restricted to symmetric
pure strategies with polynomial perturbations. It does not exclude
equilibria far from the linear one, asymmetric or mixed equilibria, or
deformations that are not differentiable in \(\varepsilon\). For
\(n=1\) global uniqueness of the one-shot equilibrium has been studied
directly: \citet{rochetvila1994} prove uniqueness in the variant where
the insider observes the noise, and \citet{mclennan2017} treat the original game under regularity restrictions; \citet{lambertostrovskypanov2018} characterize
linear equilibria of general multi-insider Gaussian information structures.
\citet{monteirotourky2026} complete \citet{mclennan2017} and prove
uniqueness among Borel-measurable strategies for \(n=1\).
We know of no
global result for \(n\ge2\). The spectrum \eqref{bl:eq:mu} is the
first-order statement for that case, and Theorem~\ref{nu:thm:main} is a
local one: \(X^*\) is the only symmetric pure-strategy equilibrium in an
explicit ball of a weighted \(C^2\) norm around it.
Theorem~\ref{mr:thm:radii} enlarges the ball to radius \(0.10\) for
\(n=1\) and \(0.045\) for \(n=2\) by a computer-assisted estimate.
Section~\ref{mt:sec:mt} shows that the saturation argument of
\citet{monteirotourky2026} does not extend to \(n\ge2\) and gives the
sharp inequality that replaces it for continuous symmetric equilibria
(Theorem~\ref{mt:thm:main}). The best-response
map itself has linearization
\(\tfrac12\bigl((n+1)M-(n-1)I\bigr)\), with diagonal
\(\nu_k=\tfrac12((n+1)\mu_k-(n-1))\); its modulus exceeds one for
\(n\ge2\) in high degrees, so best-response iteration is not a
contraction, although the equilibrium is rigid. A dynamic counterpart,
in which the perturbation is a nonlinear Markov strategy in the gap and
the filter is no longer Gaussian, is open in general; Section~\ref{nu:sec:dynamic}
proves two restricted statements and describes the obstruction, and for
one insider Sections~\ref{dn:sec:ct} and~\ref{dn:sec:dt} prove uniqueness
among smooth Markov pricing rules in continuous time and in three
discrete-time classes.
\end{remark}

\begin{theorem}[local nonlinear uniqueness; proof in Appendix~\ref{app:nonlinear_uniqueness}]\label{bl:thm:local-unique}
Let \(n\ge1\) and let \(\mathcal W\) be the space of \(g\in C^2(\mathbb R)\)
with \(\|g\|_{\mathcal W}:=\max\{\sup|g|,\ \sup\sqrt{1+w^2}\,|g'(w)|,\
\sup(1+w^2)|g''(w)|\}<\infty\). There is an explicit
\(r_{\mathrm{uniq}}(n)>0\), given in \eqref{nu:eq:radii} and tabulated in
Table~\ref{nu:tab:radii} (\(5.4\times10^{-6}\) for \(n=2\)), such that
every symmetric pure-strategy equilibrium \(X^*+g\) with
\(\|g\|_{\mathcal W}<r_{\mathrm{uniq}}(n)\) has \(g=0\). For
\(n\in\{1,2,3,4,5,6,8,10\}\) the same conclusion holds for
\(\|g\|_{\mathcal W}\le r_n\) with \(r_1=0.10\), \(r_2=0.045\),
\(r_3=0.025\), \(r_4=0.016\), \(r_5=0.011\), \(r_6=0.008\),
\(r_8=0.0044\), \(r_{10}=0.0026\); this part is computer-assisted
(Theorems~\ref{mr:thm:criterion} and~\ref{mr:thm:radii}). The proof of
the first part
(Theorem~\ref{nu:thm:main}) rests on the form of \(M\) in the Hermite
basis, \(Mh_k=\mu_kh_k+\tau_kh_{k-2}\) with
\(\tau_k=(\tfrac n{n+1})^{k-1}(n-k)\sqrt{k(k-1)}/(n+1)^2\)
(Theorem~\ref{nu:thm:hermite-bidiag}), which gives
\(\|(I-M)^{-1}\|\le\Upsilon_0(n)\) on \(L^2(\gamma)\) with equality
\(\Upsilon_0(2)=3\) (Theorem~\ref{nu:thm:upsilon}).
\end{theorem}
The neighbourhood is small and is a ball of \(\|\cdot\|_{\mathcal W}\):
perturbations that grow at infinity, neighbourhoods in \(L^2\) or Sobolev
norms, and asymmetric or mixed profiles are not covered
(Remark~\ref{nu:rem:main} and Proposition~\ref{nu:prop:tail-inversion}).

\subsection{A binary value: an economy without a linear class}

When \(v\in\{-1,+1\}\) with equal probability the linear class is not
available: the posterior is not Gaussian, the public state is the
log-odds \(\Lambda_t\), the price is \(m_t=\tanh(\Lambda_t/2)\), and a
symmetric Markov strategy is a function \(X(\Lambda)\) for the type
\(v=+1\), with \(-X(-\Lambda)\) for the type \(v=-1\). Bayes' rule is
\[
 \Lambda_t=\Lambda_{t-1}+\frac{n\,(X_+-X_-)\bigl(2y_t-n(X_++X_-)\bigr)}{2s^2},\qquad
 X_+=X(\Lambda_{t-1}),\quad X_-=-X(-\Lambda_{t-1}),
\]
and the type \(+1\) solves
\(W(\Lambda)=\max_x\E_u[x(1-m')+qW(\Lambda')]\) with
\(y=x+(n-1)X(\Lambda)+u\). The model-free ceiling on aggregate profit,
\(s\,q/\sqrt{1-q^2}\) per unit of prior standard deviation, holds for
this economy as for every other. The equilibrium is computed numerically
(Section~\ref{bl:sec:numerics}); it is a test of whether the rent ordering
and the \(\sqrt\Delta\) scale of the duopoly rent depend on the Gaussian
linear structure. Chapter~\ref{ch:nongaussian} extends the dynamic
comparison to \(n=4\) and treats general non-Gaussian laws.

The one-shot version can be solved exactly.

\begin{proposition}[one-shot binary auction]\label{bl:prop:binary}
Let \(v=\pm1\) with equal probability, \(u\sim\mathcal N(0,s^2)\), and
let \(n\ge1\) insiders know \(v\). Among symmetric pure profiles
\(x(\pm1)=\pm a\), \(a>0\), there is exactly one equilibrium,
\[
 a_n=\frac{s}{\sqrt n},\qquad P(y)=\tanh\Bigl(\frac{\sqrt n\,y}{s}\Bigr),\qquad
 \pi_n=\frac{s}{\sqrt n}\,\mathrm{m}(n),\qquad \E(v-P)^2=\mathrm m(n),
\]
where \(\mathrm m(t):=1-\E\tanh\bigl(t+\sqrt t\,Z\bigr)\),
\(Z\sim\mathcal N(0,1)\). The best response is the unique global
maximizer over all real orders. The trading intensity \(a_n\) coincides
with the Gaussian one, the profit \(\pi_n\) is strictly decreasing in
\(n\), and the residual variance \(\mathrm m(n)\) decays exponentially
in \(n\), against \(1/(n+1)\) in the Gaussian case.
\end{proposition}
\begin{proof}
Given \(a\), the log-likelihood ratio of the flow is \(2nay/s^2\), so
\(P(y)=\tanh(nay/s^2)\). An insider of type \(+1\) facing rivals at
\((n-1)a\) earns \(x\,G(x)\) with
\(G(x)=\E_u\bigl[1-\tanh\bigl(na(x+(n-1)a+u)/s^2\bigr)\bigr]\). The
function \(1-\tanh z=2/(1+e^{2z})\) is log-concave, and a Gaussian
average of translates of a log-concave function is log-concave
(Pr\'ekopa), so \(\ln x+\ln G(x)\) is strictly concave on \(x>0\). For
\(x<0\) the payoff is negative. The first-order condition therefore
characterizes the global best response. At \(x=a\) the argument of the
hyperbolic tangent is \(\ell=na(na+u)/s^2\sim\mathcal N(t,t)\) with
\(t=n^2a^2/s^2\). For such a variable
\(\E\tanh\ell=\E\tanh^2\ell\), because \(2\ell\) is a log-likelihood
ratio under its own hypothesis. Hence
\(\E\operatorname{sech}^2\ell=1-\E\tanh\ell\) and the first-order
condition \(G(a)+aG'(a)=0\) reads
\[
 \bigl(1-\E\tanh\ell\bigr)\Bigl(1-\frac{na^2}{s^2}\Bigr)=0 ,
\]
whose only root is \(a^2=s^2/n\), so \(t=n\). The profit is
\(a\,G(a)\), and \(\E(v-P)^2=1-\E\tanh^2\ell=\mathrm m(n)\). The
function \(\mathrm m\) is the minimum mean-square error of a binary
input in Gaussian noise at signal-to-noise ratio \(t\); it is strictly
decreasing with \(\mathrm m(t)\le e^{-t/2}\), which gives the last two
statements.
\end{proof}

Mixed and asymmetric equilibria of the binary auction are not excluded
by this argument.

\section{Numerical verification}\label{bl:sec:numerics}

All computations use units \(\nu=\sigma=\Sigma_0=1\), so that
\(\Gmax=1/\sqrt2\). The computations cover the heterogeneous-signal recursion
(Sections~\ref{bl:sec:hetero}--\ref{bl:sec:limits}), the rigidity
operator and the one-shot binary auction (Theorem~\ref{bl:thm:rigid} and
Proposition~\ref{bl:prop:binary}), and the dynamic binary auction. The
scripts are not part of the public repository.

\subsection{Heterogeneous signals}

\emph{Method.} For each \((n,\Delta)\) the equilibrium curve
\(r=R(\theta)\) of \eqref{bl:eq:rec} is computed by backward iteration from
the asymptotic regime of Proposition~\ref{bl:prop:saddle}, with a burn-in
that contracts the seeding error below rounding, and the path for a
given \(\rho\) is then generated forward along the curve. The grid is
\(n\in\{2,3,4,5\}\),
\(\Delta\in\{1,\allowbreak\tfrac14,\allowbreak\tfrac1{16},\allowbreak\tfrac1{64},\allowbreak\tfrac1{256},\allowbreak\tfrac1{1024}\}\),
\(\rho\in\{0.05,\allowbreak 0.2,\allowbreak 0.5,\allowbreak 0.8,\allowbreak 0.9,\allowbreak 0.95,\allowbreak 0.99,\allowbreak 0.999,\allowbreak 0.9999,\allowbreak 0.99999,\allowbreak 1\}\).

\emph{Accuracy.} The largest residual of \eqref{bl:eq:rec} along any path
is \(9.6\times10^{-11}\). At \(\rho=1\) the path sum reproduces the
baseline closed form to \(8\times10^{-16}\). The continuous-time
quadrature for \(n=2\) agrees with the exponential-integral formula of
Corollary~\ref{bl:cor:duopoly} to \(2.7\times10^{-13}\). As
\(\theta\downarrow0\) the curve tends to the baseline root:
\(|R(10^{-10})-r_n^*(q)|\le1.1\times10^{-6}\), the largest value
occurring for \(n=2\), \(\Delta=\tfrac1{1024}\), where \(R\) approaches
its limit like a fractional power of \(\theta\).

\emph{Independent test of the first-order condition.} The recursion was
checked without using its derivation. For \(n\in\{2,3\}\),
\(\rho\in\{0.5,0.9,0.99\}\), \(\Delta\in\{1,\tfrac1{16},\tfrac1{256}\}\),
the expected profit of an insider who scales his intensity by
\(1+\eta\), at all dates or at a single date, was computed by exact
covariance propagation. The relative derivative at \(\eta=0\) is at
most \(9\times10^{-11}\) and every second derivative is negative. A
separate computation of the best response over all adapted strategies,
by Kalman filtering and a Riccati recursion, gains at most
\(2.4\times10^{-14}\) relative to \(\pi_n\).

\emph{Conditions \eqref{bl:eq:H}.} On the whole grid
\(\max_tK_t\le0.4844<1\), and
\(\min_t4\tilde A_tC_t/(B_t\phi_{t-1}r_t)^2\ge1\), with equality only at
\(\rho=1\).

\begin{table}[!htbp]\centering\small
\caption{Duopoly rent \(\pi_2(\rho,\Delta)\). The last column is the
closed form of Corollary~\ref{bl:cor:duopoly}; the last row is the baseline
\(\rho=1\).}\label{bl:tab:pi2}
\begin{tabular}{lrrrrr}
\toprule
\(\rho\) & \(\Delta=1\) & \(\Delta=\tfrac1{16}\) & \(\Delta=\tfrac1{256}\) & \(\Delta=\tfrac1{1024}\) & \(\Delta=0\)\\
\midrule
0.5 & 0.100425 & 0.249848 & 0.269196 & 0.270272 & 0.270633\\
0.9 & 0.113922 & 0.249008 & 0.250538 & 0.250265 & 0.250170\\
0.99 & 0.114581 & 0.202648 & 0.147643 & 0.139083 & 0.135632\\
0.999 & 0.114564 & 0.182921 & 0.090437 & 0.071776 & 0.061020\\
0.99999 & 0.114559 & 0.174986 & 0.060074 & 0.033597 & 0.009741\\
1 & 0.114559 & 0.174351 & 0.056256 & 0.028552 & 0\\
\bottomrule
\end{tabular}
\end{table}

\begin{table}[!htbp]\centering\small
\caption{Lifetime-weighted error \(\bar V_n/\Sigma_0\) at
\(\Delta=\tfrac1{1024}\); continuous-time value in parentheses.}\label{bl:tab:V}
\begin{tabular}{lrrrr}
\toprule
\(\rho\) & \(n=1\) & \(n=2\) & \(n=3\) & \(n=5\)\\
\midrule
0.5 & 0.66726 & 0.51442 (0.51376) & 0.40308 (0.40224) & 0.27789 (0.27683)\\
0.99 & 0.34118 & 0.02078 (0.01859) & 0.00906 (0.00744) & 0.00509 (0.00381)\\
1 & 0.33452 & 0.00207 & 0.00145 & 0.00121\\
\bottomrule
\end{tabular}
\end{table}

\emph{Findings.}
\begin{enumerate}
\item Table~\ref{bl:tab:pi2} shows both edges. Along each row with
 \(\rho<1\) the rent converges to the positive continuous-time value;
 along the last row it vanishes like \(\sqrt\Delta\). Down each column
 it converges to the baseline value. The convergence is far from
 uniform: at \(\rho=0.99999\) and \(\Delta=\tfrac1{1024}\) the rent is
 still \(3.45\) times its continuous-time limit.
\item Rent descent \(\pi_n>\pi_{n+1}\) holds at every grid point
 (\(n=1,\dots,4\)) and for the continuous-time values at 54 values of
 \(\rho\in[0.01,0.9999]\) (\(n=1,\dots,7\)). For the continuous-time
 values it is proved for all \(n\) and \(\rho\) in
 Theorem~\ref{rd:thm:descent}; for the discrete values at a given
 \(\Delta>0\) it is numerical. The smallest relative
 margins \((\pi_n-\pi_{n+1})/\pi_n\) are \(0.315,0.205,0.155,0.125\) in
 discrete time and \(0.350,0.196,0.142,0.112,0.092,0.079,0.069\) in
 continuous time.
\item The supremum of \(\pi_2^c/\pi_1^c\) is
 \(\tfrac{\sqrt2}2e^{1/2}E_1(\tfrac12)=0.652596\), approached as
 \(\rho\downarrow0\). In discrete time the ratio reaches \(0.6847\) at
 \(\Delta=1\), \(\rho=0.05\), so the continuous-time supremum does not
 bound the discrete ratio.
\item As \(\rho\uparrow1\),
 \(\pi_2^c=\sqrt{1-\rho}\,\bigl(\tfrac14\ln\tfrac1{1-\rho}+\tfrac14(\ln4-\gamma_{\mathrm E})\bigr)(1+o(1))\);
 a fit gives the coefficients \(0.249992\) and \(0.202382\) against
 \(0.25\) and \(0.202270\). For \(n\ge3\),
 \(\pi_n^c\approx C_n\sqrt{1-\rho}\) with the constants of
 Table~\ref{bl:tab:In}; the ratio of the direct value to the asymptote at
 \(\rho=0.99999\) is \(0.985\) for \(n=3\) and above \(0.998\) for
 \(n\ge4\).
\item Near the corner, along \(\rho=1-x\Delta\), the ratio
 \(\pi_n(\rho,\Delta)/\pi_n^c(\rho)\) stabilizes as
 \(\Delta\downarrow0\) (for \(n=2\): about \(1.18\) at \(x=1\) and
 \(1.03\) at \(x=10\)). The ratio \(\pi_2(\rho,\Delta)/\pi_2(1,\Delta)\)
 does not: it drifts like \(\ln(1/\Delta)\), in line with the logarithm
 of Corollary~\ref{bl:cor:duopoly}. For \(n\ge3\) it appears to converge.
 Item (b) of Numerical result~\ref{bl:num:interior} is to be read with this
 qualification.
\end{enumerate}

\begin{table}[!htbp]\centering\small
\caption{Constants of Proposition~\ref{bl:prop:n3}, and \(C_n\) in
\(\pi_n^c\approx C_n\sqrt{1-\rho}\) at unit parameters.}\label{bl:tab:In}
\begin{tabular}{lrrrrrr}
\toprule
\(n\) & 3 & 4 & 5 & 6 & 7 & 8\\
\midrule
\(I_n\) & 1.7762066 & 1.2533141 & 1.0751942 & 0.9849701 & 0.9303643 & 0.8937338\\
\(J_n\) & 0.9375657 & 0.6556795 & 0.5584112 & 0.5089034 & 0.4788698 & 0.4586963\\
\(C_n\) & 0.558208 & 0.271350 & 0.172031 & 0.122359 & 0.093017 & 0.073894\\
\bottomrule
\end{tabular}
\end{table}

\subsection{Rigidity and the one-shot binary auction}

The operator \(M\) was computed in exact arithmetic on monomials of
degree \(k\le10\) for \(n\le6\): it is triangular with diagonal
\eqref{bl:eq:mu} in every case, the eigenvalue closest to one is
\(\mu_0=n/(n+1)\), and \(I-M\) on polynomials of degree at most ten has
smallest singular value at least \(0.139\) in the Hermite basis. A
finite-difference computation of the true nonlinear best response to
\(X_\varepsilon=\beta v+\varepsilon v^k\), with the price obtained from
Bayes' rule by quadrature, reproduces the linearization with an error
that is first order in \(\varepsilon\) (for \(n\le3\), \(k\le5\),
\(|v|\le2.5\); the constants grow quickly with \(k\)). For
Proposition~\ref{bl:prop:binary}, a scan over \(a\) and over all real
orders at \(n\le6\) and \(s^2\in\{0.01,0.1,1,10\}\) finds a single
fixed point, equal to \(s/\sqrt n\) to \(4\times10^{-15}\). At
\(s=1\) the profits are
\(\pi_1,\dots,\pi_6=0.449600,\,0.163355,\,0.071775,\,0.034299,\,0.017201,\,0.008904\),
against \(0.5,\,0.235702,\,0.144338,\,0.1,\,0.074536,\,0.058321\) for a
Gaussian value of the same variance.

\subsection{The dynamic binary auction}

\emph{Method.} The symmetric Markov equilibrium in the public log-odds
is computed for \(n\in\{1,2,3\}\) and \(\Delta=2^{-j}\),
\(j=0,\dots,12\), on a grid of 321 points in
\(\Lambda\in[-16,16]\) with 40 Gauss--Hermite nodes, by a Newton
iteration on the strategy with an inner dynamic program for the best
response. All 39 cases converge. The Bellman and first-order
residuals are below \(10^{-14}\). A direct maximization of the
discretized objective moves the standardized order
\(X/\sqrt\Delta\) by at most \(3.3\times10^{-4}\), \(1.4\times10^{-3}\)
and \(3.6\times10^{-3}\) for \(n=1,2,3\) on \(|\Lambda|\le10\), and a wide
scan over real orders at nine states finds a single maximum. Changing the grid, the
range (\(\pm22\)) or the quadrature (80 nodes) moves profits by at most
\(3.8\times10^{-4}\) and errors by at most \(1.1\times10^{-3}\) in
relative terms; damped best-response iteration did not converge and was
not used. Several starting points lead to
the same solution where they converge; a start at twice the Gaussian
intensity often does not converge. Aggregate profit stays below the
model-free ceiling in every case (at most \(0.80\) of it). These are
numerical results about the equilibrium that the iteration finds;
existence and uniqueness are not proved.

\begin{table}[!htbp]\centering\small
\caption{Binary value, unit prior variance: per-insider profit and
lifetime-weighted error; Gaussian linear benchmark in parentheses.}\label{bl:tab:binary}
\begin{tabular}{lrrrrrr}
\toprule
\(\Delta\) & \(\pi_1\) & \(\pi_2\) & \(\pi_3\) & \(\bar V_1\) & \(\bar V_2\) & \(\bar V_3\)\\
\midrule
\(1\) & 0.2205 (0.2522) & 0.0760 (0.1146) & 0.0312 (0.0673) & 0.793 & 0.705 & 0.668\\
\(2^{-4}\) & 0.5277 (0.6477) & 0.1217 (0.1744) & 0.0310 (0.0778) & 0.490 & 0.1255 & 0.0756\\
\(2^{-8}\) & 0.5619 (0.7030) & 0.0634 (0.0563) & 0.00885 (0.0226) & 0.4736 & 0.0173 & 0.00503\\
\(2^{-12}\) & 0.5643 (0.7068) & 0.0270 (0.0143) & 0.00223 (0.00571) & 0.4732 & 0.00246 & 0.000316\\
\bottomrule
\end{tabular}
\end{table}

\emph{Findings.}
\begin{enumerate}
\item \emph{Ordering.} \(\pi_1>\pi_2>\pi_3\) at every \(\Delta\), and
 \(\pi_2/\pi_1\) falls from \(0.345\) at \(\Delta=1\) to \(0.048\) at
 \(\Delta=2^{-12}\). The monopoly window opens as the clock speeds up,
 as in the Gaussian economy.
\item \emph{Monopoly.} \(\pi_1\) converges to about \(0.5642\) and \(\bar V_1\)
 to about \(0.473\). The continuous-time limit is known in closed form:
 it is the random-announcement model of \citet{backbaruch2004} (see also
 \citet{andersonsmith2013,cetin2018}), and
 Corollary~\ref{ng:cor:binary} gives
 \(\pi_1=\pi^{-1/2}=0.56419\) and
 \(\bar V_1=1-4(\sqrt2-1)/\pi=0.47261\) at unit parameters. Convergence
 of the computed discrete equilibrium values to this limit is observed
 numerically. What is proved is that the limit is attained, with error
 \(O(\Delta)\), by exact-pricing \(\varepsilon\)-equilibria of the
 discrete game (Theorem~\ref{ng:thm:discrete}); exact discrete existence
 is proved for one auction at every belief and for two auctions with a
 first-auction position limit (Section~\ref{be:sec:exact}), while
 longer horizons and convergence of exact discrete equilibria remain
 open.
 The limiting error is not \(\tfrac13\): the value one third
 belongs to the Gaussian prior, and with a binary value the single
 insider leaves almost half of the prior variance in the price.
\item \emph{Three insiders.} \(\pi_3/\sqrt\Delta\to0.143\) and
 \(\bar V_3/\Delta\to1.293\); local log-log slopes are \(0.499\) and
 \(0.999\) at the fine end. The Gaussian rates \(\sqrt\Delta\) and
 \(\Delta\) hold.
\item \emph{Two insiders.} The duopoly does not follow the Gaussian
 rates on the computed range. The local slope of \(\ln\pi_2\) in
 \(\ln\Delta\) rises slowly and reaches \(0.319\) at
 \(\Delta=2^{-12}\), and that of \(\ln\bar V_2\) is about \(0.70\) and
 falling slowly; \(\pi_2/\sqrt\Delta\) grows from \(0.49\) at
 \(\Delta=2^{-4}\) to \(1.73\) at \(\Delta=2^{-12}\). At
 \(\Delta\le2^{-8}\) the binary duopoly rent exceeds the Gaussian one.
 The rent still vanishes, so the window still opens, but the threshold
 interval for a given cost is not of order \(k^2\); the formal rate
 gives order \(k^3\). The exponent does not tend to \(\tfrac12\) with a
 logarithmic correction. A formal matched expansion gives \(\pi_2\) of
 order \(\Delta^{1/3}\), with
 \(\pi_2/\sqrt\Delta\simeq0.440\,(\nu\Delta)^{-1/6}\) at unit parameters
 (Formal result~\ref{ba:res:main}), and solutions down to
 \(1-q=10^{-10}\) agree with the constant to \(0.3\%\)
 (Numerical result~\ref{ba:num:branch}); the local slope \(0.319\) at
 \(\Delta=2^{-12}\) is consistent with the limit \(\tfrac13\). The
 proved statements are the bound
 \(\pi_n\le(\sigma/n)\sqrt{2\ln2\,\bar V_n/\nu}\) for every profile
 (Corollary~\ref{br:cor:pif}), \(\pi_2=O(\Delta^{1/6})\) under two
 one-sided structural hypotheses on the equilibrium
 (Corollary~\ref{bd:cor:A}), and the fourth-order balance of the
 expansion for profiles with a constant signal size
 (Theorem~\ref{bd:thm:B}); existence of the equilibrium is open
 (Section~\ref{ng:sec:duopoly-rate}).
\item \emph{Shape.} The ratio \(X(\Lambda)/(1-m)\) is far from constant
 in \(\Lambda\), so the strategy is not linear in the price gap. For
 \(n=2\) and \(\Delta\le2^{-6}\) the computed strategy of the type
 \(+1\) is slightly negative at \(\Lambda=6\), where the price is
 already within \(0.5\) per cent of the value. The scan over all real
 orders confirms that this order is the best response on the grid. It
 persists down to \(1-q=10^{-10}\) on finer and wider grids and is the
 term \(-d'/2\) of the leading-order policy of the formal expansion
 (Section~\ref{mod:ba}): where the signal size rises with \(|\Lambda|\),
 a purchase moves the belief to a region in which the remaining
 information is revealed faster. Profits are insensitive to it.
\end{enumerate}

\section{Scope, assumptions and open points}\label{bl:sec:scope}

\begin{enumerate}
\item \emph{Information structure.} Signals are \(s_i=v+\varepsilon_i\)
 with independent, identically distributed Gaussian errors. Asymmetric
 precisions, correlated errors, and signals that arrive over time are
 not treated. Entry is observable and takes place before trading; the
 entry stage with dispersed signals is used only through the profit
 function \(\pi_n(\rho,\Delta)\).
\item \emph{Class.} For \(\rho<1\) the equilibrium is sought among
 symmetric profiles that are linear in the public surprise of the own
 signal, with deterministic coefficients. No uniqueness is claimed
 outside this class.
\item \emph{Discrete time, \(\rho<1\).} Existence and uniqueness of the
 equilibrium in the class, the conditions \eqref{bl:eq:H}, convergence
 to the continuous-time values as \(\Delta\downarrow0\) and continuity at
 \(\rho=1\) for fixed \(\Delta\) are proved for all \(n\ge2\),
 \(\Delta>0\) and \(\rho\in(0,1)\) (Section~\ref{dh:sec:normal} to
 Section~\ref{dh:sec:limit}). Rent descent
 \(\pi_n(\rho,\Delta)>\pi_{n+1}(\rho,\Delta)\) is proved for
 \(\Delta<\Delta_0(N,\rho)\) at fixed \(\rho\) and pool size \(N\)
 (Corollary~\ref{rd:cor:cons}); at a given \(\Delta>0\) it is numerical,
 and so is the joint crossover in \((1-\rho)/(\nu\Delta)\).
\item \emph{Continuous time, \(\rho<1\).} Theorem~\ref{bl:thm:ct} is proved
 within the stated class and admissibility conditions. The filtering
 steps use the standard innovation representation. Rent descent
 \(\sqrt{n+1}\,\pi_{n+1}^c<\sqrt n\,\pi_n^c\) is proved for all \(n\ge1\)
 and \(\rho\in(0,1)\) (Theorem~\ref{rd:thm:descent}).
\item \emph{Order of limits.} Theorem~\ref{bl:thm:edges} and
 Corollary~\ref{bl:cor:law} compare the edge \(\rho=1\) of the discrete
 model with the edge \(\Delta=0\), which is the limit of the discrete
 games at fixed \(\rho<1\) (Corollary~\ref{dh:cor:limit}).
 Mixed-strategy entry with dispersed signals is not analysed.
\item \emph{Nonlinear strategies.} Proposition~\ref{bl:prop:nodev} settles
 deviations. Theorem~\ref{bl:thm:rigid} is a first-order statement for the
 one-shot game and Theorems~\ref{nu:thm:main} and~\ref{mr:thm:radii} are local ones in a
 weighted \(C^2\) ball (radius \(0.045\) for \(n=2\), computer-assisted).
 Global uniqueness for \(n\ge2\) remains open; Section~\ref{mt:sec:mt}
 reduces it to a moment inequality and proves a sharp necessary condition. For the
 dynamic game, Propositions~\ref{nu:thm:levy-cramer}
 and~\ref{nu:thm:ct-unique} cover two restricted classes, and for one
 insider Theorems~\ref{dn:thm:unique}, \ref{dn:thm:condaffine}
 and~\ref{dn:thm:psiaffine} and Corollary~\ref{dn:cor:gap} cover a smooth
 Markov class in continuous time and three discrete-time classes;
 uniqueness beyond them remains open.
 The dynamic binary-value results are numerical and concern Markov strategies
 in the public belief.
\item \emph{Relation to earlier work.} The discrete recursion is that of
 \citet{fosterviswanathan1996} with a geometric deadline, and the
 continuous-time equilibrium is that of \citet{backcaowillard2000} in a
 new clock. Under \(t=1-e^{-2\nu T}\) their fixed-horizon solution gives
 the closed forms \eqref{bl:eq:h}--\eqref{bl:eq:pic}: the inversion of an
 incomplete gamma function (their Theorem~1 and equation~(42$'$)), the
 elementary duopoly path (their Corollary~1) and, after multiplication
 by \(\Gmax\sqrt{\kappa_n}\), the rent \eqref{rd:eq:closed} (their
 Corollary~3). What is added is the reading for a random deadline, the
 proof of rent descent and the order-of-limits statements for the entry
 problem. A targeted search of the later literature on trading with
 random deadlines found a single informed trader in every paper
 \citep{backbaruch2004,collindufresnefos2016,cetin2018,corcueradinunno2018,banerjeebreondrish2020},
 the fixed-horizon results of \citet{choilarsen2026} for several, and
 concurrent correlated-signal trading with quadratic costs in
 \citet{armiliocampicetin2026}. A later search added the small-horizon
 uniqueness result of \citet{qiaozhang2025}, which does not assume a
 Markovian bridge, and the continuous-time back-running model of
 \citet{dengheluowang2026}; both have a fixed horizon.
 Such a search is not exhaustive.
\end{enumerate}

\endgroup

% ===== module rd =====
\begingroup
\providecommand{\Gmax}{}\renewcommand{\Gmax}{G_{\max}}
\providecommand{\E}{}\renewcommand{\E}{\mathbb E}
\providecommand{\Cov}{}\renewcommand{\Cov}{\operatorname{Cov}}
\section{Rent descent with dispersed signals for every number of insiders}\label{mod:rd}

The entry analysis of Corollary~\ref{bl:cor:law} rests on rent descent,
\(\pi_n^c(\rho)>\pi_{n+1}^c(\rho)\), for the continuous-time values of
Theorem~\ref{bl:thm:ct}. This section proves it for every \(n\ge1\) and
every \(\rho\in(0,1)\), in the stronger form
\(\sqrt{n+1}\,\pi_{n+1}^c(\rho)<\sqrt n\,\pi_n^c(\rho)\)
(Theorem~\ref{rd:thm:descent}). The proof rests on an identity that
removes the differential equation \eqref{bl:eq:xi} from the profit
integral \eqref{bl:eq:pic}: \(\pi_n^c(\rho)\) is a ratio of two
incomplete gamma functions (Theorem~\ref{rd:thm:closed}). In that form
the profit is the cartel bound \(\Gmax\sqrt{\kappa_n}/n\) times the
cosine of an angle in \(L^2\), and descent follows from two monotonicity
properties of that cosine. The results concern the continuous-time
values. In discrete time they give descent for all sufficiently small
\(\Delta\) at fixed \(\rho\) and fixed pool size; descent at a given
\(\Delta>0\) with \(\rho<1\) remains numerical
(Section~\ref{rd:sec:scope}).

\subsection{Setting}

The notation is that of Section~\ref{bl:sec:ct}. There are \(n\ge2\)
insiders with signals of pairwise correlation \(\rho\in(0,1)\),
\(\kappa_n=n\rho/(1+(n-1)\rho)\), \(a_n=4(n-1)/n\),
\(g_n(\xi)=\xi^{1-a_n}e^{\xi}\,\Gamma(a_n-1,\xi)\),
\(\Gmax=\sigma\sqrt{\Sigma_0/(2\nu)}\), and \(\xi(\tau)\) is the solution
of \eqref{bl:eq:xi} with initial value
\[
 \xi_0=\frac{2\theta_0}{n}=\frac{2(n-1)(1-\rho)}{n\,(1+(n-1)\rho)} .
\]
The per-insider profit \(\pi_n^c(\rho)\) of the unique equilibrium in
the linear class is given by \eqref{bl:eq:pic}. For one insider,
\(\pi_1^c(\rho)=\sqrt\rho\,\Gmax\) (Theorem~\ref{bl:thm:edges}(1)).
Throughout this section,
\[
 b_n:=\frac{a_n}2-1=1-\frac2n\in[0,1),\qquad
 y_n:=\frac{1-\rho}{1+(n-1)\rho}\in(0,1),\qquad
 x_n:=\frac{\xi_0}2=\frac{1+b_n}2\,y_n .
\]
For \(b\ge0\) and \(x>0\) put
\begin{equation}\label{rd:eq:ND}
 N_b(x):=\int_x^\infty s^{b-1}e^{-s}\,ds=\Gamma(b,x),\qquad
 D_b(x):=\int_x^\infty s^{2b}e^{-2s}\,ds=2^{-2b-1}\,\Gamma(2b+1,2x),
\end{equation}
\begin{equation}\label{rd:eq:T}
 T_b(x):=\frac{\sqrt x\,N_b(x)}{\sqrt{D_b(x)}} .
\end{equation}
In this section \(s\) and \(v\) are variables of integration, and the
letters \(p\), \(q\), \(R\), \(\omega\), \(\ell\) and \(w\) introduced in
the proofs below are local; in particular \(q\) is not the survival
factor \(e^{-\nu\Delta}\).

\subsection{The closed form}

\begin{theorem}[closed form of the rent]\label{rd:thm:closed}
For every \(n\ge2\) and \(\rho\in(0,1)\),
\begin{equation}\label{rd:eq:closed}
 \pi_n^c(\rho)=\Gmax\,\frac{\sqrt{\kappa_n}}{n}\;T_{b_n}(x_n)
 =\Gmax\,\frac{\sqrt{\kappa_n\,\xi_0}}{n}\;
 \frac{2^{\,a_n/2-1}\,\Gamma\bigl(\tfrac{a_n}2-1,\tfrac{\xi_0}2\bigr)}{\sqrt{\Gamma(a_n-1,\xi_0)}} .
\end{equation}
\end{theorem}

\begin{proof}
Write \(a=a_n\), \(g=g_n\). Differentiating the definition of \(g\),
\begin{equation}\label{rd:eq:gode}
 \xi\,g'(\xi)=(\xi+1-a)\,g(\xi)-1,
 \qquad\text{that is}\qquad
 \frac1{\xi g(\xi)}=1+\frac{1-a}{\xi}-\frac{g'(\xi)}{g(\xi)} .
\end{equation}
Since \(g>0\), the solution of \eqref{bl:eq:xi} is strictly increasing.
It exists for all \(\tau\ge0\) and is unbounded, because \(\xi g(\xi)\) is
continuous and positive on \([\xi_0,\infty)\) and tends to \(1\) at
infinity, so that \(d\xi/d\tau\) is bounded above and bounded away from
zero along the path. Use \(\xi\) as the variable of integration. By
\eqref{bl:eq:xi} and \eqref{rd:eq:gode}
the time at which the path reaches \(\xi\) is
\[
 \tau(\xi)=\int_{\xi_0}^{\xi}\frac{du}{2u\,g(u)}
 =\frac12\Bigl[(\xi-\xi_0)+(1-a)\ln\frac{\xi}{\xi_0}-\ln\frac{g(\xi)}{g(\xi_0)}\Bigr],
\]
so that
\begin{equation}\label{rd:eq:etau}
 e^{-\tau(\xi)}=e^{-(\xi-\xi_0)/2}\Bigl(\frac{\xi}{\xi_0}\Bigr)^{(a-1)/2}\Bigl(\frac{g(\xi)}{g(\xi_0)}\Bigr)^{1/2}.
\end{equation}
With \(d\tau=d\xi/(2\xi g)\) the profit integral in \eqref{bl:eq:pic} becomes
\[
 \frac{\sqrt{\xi_0}}2\int_{\xi_0}^\infty e^{-\tau(\xi)}\,\xi^{-3/2}g(\xi)^{-1/2}\,d\xi
 =\frac{\sqrt{\xi_0}}2\;\frac{e^{\xi_0/2}\,\xi_0^{(1-a)/2}}{\sqrt{g(\xi_0)}}\int_{\xi_0}^\infty e^{-\xi/2}\,\xi^{a/2-2}\,d\xi ,
\]
because the factor \(g(\xi)^{1/2}\) of \eqref{rd:eq:etau} cancels
\(g(\xi)^{-1/2}\). The last integral equals
\(2^{a/2-1}\Gamma(a/2-1,\xi_0/2)\), and
\(e^{\xi_0}\xi_0^{1-a}/g(\xi_0)=1/\Gamma(a-1,\xi_0)\). This gives the
second expression in \eqref{rd:eq:closed}. The first follows from
\(a/2-1=b_n\), \(a-1=2b_n+1\), \(\xi_0=2x_n\) and \eqref{rd:eq:ND}.
\end{proof}

For \(n=2\), \(b_2=0\), \(N_0=E_1\) and \(D_0(x)=e^{-2x}/2\), and
\eqref{rd:eq:closed} is the duopoly formula of
Corollary~\ref{bl:cor:duopoly}.

\begin{corollary}[cartel bound and the constants of fast revelation]\label{rd:cor:bound}
Let \(n\ge2\) and \(\rho\in(0,1)\).
\begin{enumerate}
\item \(0<T_{b}(x)<1\) for all \(b\ge0\), \(x>0\). Hence
 \(\pi_n^c(\rho)<\Gmax\sqrt{\kappa_n}/n\).
\item For \(n\ge3\) the constant \(I_n\) of
 Proposition~\ref{bl:prop:n3} is
 \[
  I_n=\frac{2^{\,b_n-1}\,\Gamma(b_n)}{\sqrt{\Gamma(2b_n+1)}},\qquad b_n=1-\frac2n .
 \]
\end{enumerate}
\end{corollary}

\begin{proof}
(1) On the half line \((x,\infty)\) let \(f(s)=s^be^{-s}\) and
\(k(s)=1/s\). Then \(N_b=\langle f,k\rangle\), \(D_b=\|f\|^2\) and
\(\|k\|^2=1/x\) in \(L^2(x,\infty)\), so
\begin{equation}\label{rd:eq:cos}
 T_b(x)=\frac{\langle f,k\rangle}{\|f\|\,\|k\|}
\end{equation}
is the cosine of the angle between \(f\) and \(k\). It is positive, and
it is below one by the Cauchy--Schwarz inequality, strictly because
\(f\) is not a multiple of \(k\).
(2) For \(b>0\), \(N_b(x)\to\Gamma(b)\) and
\(D_b(x)\to2^{-2b-1}\Gamma(2b+1)\) as \(x\downarrow0\). Insert this in
\eqref{rd:eq:closed} with \(\kappa_n\to1\) and \(x_n=\xi_0/2\downarrow0\)
as \(\rho\uparrow1\): this gives
\(\pi_n^c(\rho)\sim\tfrac2n\Gmax\sqrt{\xi_0}\,2^{b_n-1}\Gamma(b_n)/\sqrt{\Gamma(2b_n+1)}\),
and the constant is \(I_n\) by Proposition~\ref{bl:prop:n3}.
\end{proof}

The bound in (1) has a direct reading. The quantity
\(\Gmax\sqrt{\kappa_n}\) is the profit of a single trader who holds all
\(n\) signals, so \(\Gmax\sqrt{\kappa_n}/n\) is the per-member profit of
a cartel, and \(T_{b_n}(x_n)\) is the fraction of it that survives
competition. The values of \(I_n\) from (2) agree with
Table~\ref{bl:tab:In} to all printed digits
(\(I_3=1.7762066\), \(I_8=0.8937338\)). No closed form is obtained for
the constants \(J_n\) of the error.

\subsection{Two monotonicity lemmas}

\begin{lemma}\label{rd:lem:A}
For every \(b\in[0,1)\) the function \(x\mapsto x\,T_b(x)^2\) is strictly
increasing on \((0,\infty)\).
\end{lemma}

\begin{proof}
Let \(p:=x^be^{-x}/N_b(x)\) and \(q:=x^{2b+1}e^{-2x}/D_b(x)\). By
\eqref{rd:eq:T},
\[
 x\,\frac{d}{dx}\ln\bigl(x\,T_b(x)^2\bigr)=2-2p+q,
\]
and it is enough to show \(1-p+q/2>0\).

\emph{Bound on \(p\).} Let \(R(x):=x^be^{-x}/(x+1-b)\). A direct
computation gives
\[
 R'(x)=-x^{b-1}e^{-x}\Bigl(1-\frac{1-b}{(x+1-b)^2}\Bigr)>-x^{b-1}e^{-x}=N_b'(x),
\]
since \(b<1\). Both \(R\) and \(N_b\) vanish at infinity, so
\(N_b(x)>R(x)\) for every \(x>0\), that is,
\begin{equation}\label{rd:eq:p}
 p<x+1-b .
\end{equation}

\emph{Bound on \(q\).} Integration by parts gives
\[
 D_b(x)=\tfrac12x^{2b}e^{-2x}+b\int_x^\infty s^{2b-1}e^{-2s}\,ds\le\tfrac12x^{2b}e^{-2x}+\frac bx\,D_b(x).
\]
If \(x>b\), this is \(q\ge2(x-b)\), and with \eqref{rd:eq:p},
\(1-p+q/2>1-(x+1-b)+(x-b)=0\). If \(x\le b\), then \(q>0\) and
\eqref{rd:eq:p} give \(1-p+q/2>b-x\ge0\).
\end{proof}

For the second lemma, rescale \(s=(1+b)v\) in \eqref{rd:eq:ND} and put
\(\omega(v):=v\,e^{-v}\). Then
\(N_b(x)=(1+b)^b\int_{x/(1+b)}^\infty v^{-1}\omega^b e^{-v}\,dv\) and
\(D_b(x)=(1+b)^{2b+1}\int_{x/(1+b)}^\infty\omega^{2b}e^{-2v}\,dv\), and
the powers of \(1+b\) cancel in \eqref{rd:eq:T}:
\begin{equation}\label{rd:eq:Ttilde}
 \tilde T(b,y):=T_b\Bigl(\frac{1+b}2\,y\Bigr)
 =\sqrt{\frac y2}\;\frac{\displaystyle\int_{y/2}^\infty v^{-1}\omega(v)^{b}\,e^{-v}\,dv}
 {\Bigl(\displaystyle\int_{y/2}^\infty\omega(v)^{2b}\,e^{-2v}\,dv\Bigr)^{1/2}} .
\end{equation}
In the variables \((b,y)\) the lower limit of integration does not
depend on \(b\).

\begin{lemma}\label{rd:lem:B}
For every \(y>0\) the function \(b\mapsto\tilde T(b,y)\) is strictly
decreasing on \([0,\infty)\).
\end{lemma}

\begin{proof}
Fix \(y\) and let \(\mathbb P_b\) and \(\mathbb Q_b\) be the probability
measures on \((y/2,\infty)\) with densities proportional to
\(v^{-1}\omega^be^{-v}\) and \(\omega^{2b}e^{-2v}\). Let
\(\ell:=\ln\omega=\ln v-v\). On \((y/2,\infty)\) and for \(b\) in a
compact subset of \([0,\infty)\), the integrands in \eqref{rd:eq:Ttilde}
and their \(b\)-derivatives \(\ell\,v^{-1}\omega^be^{-v}\) and
\(2\ell\,\omega^{2b}e^{-2v}\) are bounded in absolute value by a constant
multiple of \((1+v)^{c}e^{-v}\) for some \(c\), which is integrable.
Differentiation under the integral sign therefore gives
\[
 \frac{\partial}{\partial b}\ln\tilde T(b,y)=\E_{\mathbb P_b}[\ell]-\E_{\mathbb Q_b}[\ell].
\]
The density of \(\mathbb Q_b\) with respect to \(\mathbb P_b\) is
proportional to
\[
 \frac{\omega^{2b}e^{-2v}}{v^{-1}\omega^{b}e^{-v}}=\omega^{b}\,v\,e^{-v}=\omega^{\,b+1}=e^{(b+1)\ell},
\]
a strictly increasing function of \(\ell\). Hence, with
\(w:=e^{(b+1)\ell}\) and \(\ell'\) an independent copy of \(\ell\) under
\(\mathbb P_b\),
\[
 \E_{\mathbb Q_b}[\ell]-\E_{\mathbb P_b}[\ell]=\frac{\Cov_{\mathbb P_b}(w,\ell)}{\E_{\mathbb P_b}[w]}
 =\frac{\E\bigl[(e^{(b+1)\ell}-e^{(b+1)\ell'})(\ell-\ell')\bigr]}{2\,\E_{\mathbb P_b}[w]}>0,
\]
because the product inside the expectation is nonnegative, and positive
with positive probability since \(\ell\) is not constant on
\((y/2,\infty)\).
\end{proof}

Lemma~\ref{rd:lem:B} fails in the variables \((b,x)\): at \(b=0\) the
derivative \(\partial_bT_b(x)\) is negative at \(x=0.2\) and positive at
\(x=0.4\) (numerical values \(-0.094\) and \(+0.018\)). The scaling
\(x=\tfrac12(1+b)y\) places the mode of \(s^{b+1}e^{-s}\) at a point that
does not move with \(b\), and this is what makes the likelihood ratio
monotone.

\subsection{Rent descent}

\begin{theorem}[rent descent]\label{rd:thm:descent}
For every \(n\ge1\) and every \(\rho\in(0,1)\),
\begin{equation}\label{rd:eq:descent}
 \sqrt{n+1}\;\pi_{n+1}^c(\rho)<\sqrt n\;\pi_n^c(\rho).
\end{equation}
In particular \(\pi_n^c(\rho)>\pi_{n+1}^c(\rho)\), and
\(\pi_{n+1}^c(\rho)/\pi_n^c(\rho)<\sqrt{n/(n+1)}\).
\end{theorem}

\begin{proof}
Let \(n\ge2\). Since
\(\kappa_n/n=\rho/(1+(n-1)\rho)=\rho\,y_n/(1-\rho)\), Theorem~\ref{rd:thm:closed}
and \eqref{rd:eq:Ttilde} give
\begin{equation}\label{rd:eq:Psi}
 \sqrt n\,\pi_n^c(\rho)=\Gmax\sqrt{\frac{\rho}{1-\rho}}\;\Psi(b_n,y_n),
 \qquad \Psi(b,y):=\sqrt y\,\tilde T(b,y).
\end{equation}
By Lemma~\ref{rd:lem:B}, \(\Psi\) is strictly decreasing in \(b\). By
Lemma~\ref{rd:lem:A}, for \(b\in[0,1)\) it is strictly increasing in
\(y\), because
\(\Psi(b,y)^2=\tfrac{2}{1+b}\,x\,T_b(x)^2\) with
\(x=\tfrac12(1+b)y\). Now \(b_{n+1}>b_n\) and \(y_{n+1}<y_n\), so
\[
 \Psi(b_{n+1},y_{n+1})<\Psi(b_n,y_{n+1})<\Psi(b_n,y_n),
\]
which is \eqref{rd:eq:descent} for \(n\ge2\).

Let \(n=1\). By Corollary~\ref{rd:cor:bound}(1),
\(\kappa_2=2\rho/(1+\rho)\) and \(\pi_1^c(\rho)=\sqrt\rho\,\Gmax\),
\[
 \sqrt2\,\pi_2^c(\rho)<\Gmax\sqrt{\frac{\kappa_2}2}=\Gmax\sqrt{\frac{\rho}{1+\rho}}<\sqrt\rho\,\Gmax=\pi_1^c(\rho).
\]
\end{proof}

\begin{remark}[real \(n\)]
The right side of \eqref{rd:eq:closed} is defined for real \(n\ge2\), and
the proof uses only that \(b_n\) increases and \(y_n\) decreases with
\(n\). Hence \(n\mapsto\sqrt n\,\pi_n^c(\rho)\), extended by
\eqref{rd:eq:closed}, is strictly decreasing on \([2,\infty)\).
\end{remark}

\begin{remark}[the constant]\label{rd:rem:sharp}
Let \(n\ge2\). As \(\rho\downarrow0\), \(y_n\to1\), and by
\eqref{rd:eq:Psi} and the continuity of \(\tilde T\),
\[
 \lim_{\rho\downarrow0}\frac{\pi_{n+1}^c(\rho)}{\pi_n^c(\rho)}
 =\sqrt{\frac n{n+1}}\;\frac{\tilde T(b_{n+1},1)}{\tilde T(b_n,1)} .
\]
The function \(\tilde T(\cdot,1)\) is positive and continuously
differentiable on \([0,1]\) and \(b_{n+1}-b_n=2/(n(n+1))\), so the last
factor is \(1-O(n^{-2})\). The factor \(\sqrt{n/(n+1)}=1-\tfrac1{2n}+O(n^{-2})\)
in Theorem~\ref{rd:thm:descent} therefore cannot be replaced by
\(1-c/n\) with any \(c>\tfrac12\) for all \(n\) and \(\rho\). For
\(n=1\) the limit is \(\tfrac{\sqrt2}2e^{1/2}E_1(\tfrac12)\) by
Corollary~\ref{bl:cor:duopoly}. Numerically the supremum of the ratio
over \(\rho\) is approached in the limit \(\rho\downarrow0\) for every
\(n\) tested; for \(n=1,2,3\) it equals \(0.6526,\ 0.8067,\ 0.8615\).
\end{remark}

\begin{remark}[aggregate rent]\label{rd:rem:aggregate}
With identical signals the aggregate rent falls with entry:
\((n+1)\pi_{n+1}<n\pi_n\) in the baseline model of
Chapter~\ref{sec:strategic}. With dispersed signals this stronger
ordering fails. By Remark~\ref{rd:rem:sharp},
\(2\pi_2^c(\rho)/\pi_1^c(\rho)\to\sqrt2\,e^{1/2}E_1(\tfrac12)=1.3052>1\)
as \(\rho\downarrow0\): a second insider brings information that the
first does not hold, and the aggregate rent rises. What descends for
every \(\rho<1\) is \(\sqrt n\,\pi_n^c\), and with it the individual rent.
\end{remark}

\begin{corollary}[consequences]\label{rd:cor:cons}
Fix \(\rho\in(0,1)\).
\begin{enumerate}
\item \emph{Entry.} The sequence \(\pi_1^c(\rho)>\pi_2^c(\rho)>\cdots\)
 is strictly decreasing, with
 \(\pi_n^c(\rho)<\Gmax\sqrt{\rho/n}\) for \(n\ge2\), and hence
 \(\pi_n^c(\rho)\to0\). Consequently, for a cost \(0<k<\pi_1^c(\rho)\)
 that is not one of the values \(\pi_m^c(\rho)\) and a pool of
 \(N\ge2\), there is exactly one \(m\in\{1,\dots,N\}\) such that
 \(\pi_m^c(\rho)>k\) and either \(m=N\) or \(\pi_{m+1}^c(\rho)<k\). This
 is the ordering that the entry analysis of
 Corollary~\ref{bl:cor:law} requires, and it holds without assumption.
\item \emph{Window.} The lower edge of the one-insider window
 satisfies \(\pi_2^c(\rho)<\pi_1^c(\rho)/\sqrt{2(1+\rho)}\)
 (Proposition~\ref{bl:prop:window}).
\item \emph{Discrete time.} For every \(N\ge2\) there is
 \(\Delta_0(N,\rho)>0\) such that
 \(\pi_n(\rho,\Delta)>\pi_{n+1}(\rho,\Delta)\) for all \(1\le n<N\) and
 all \(0<\Delta<\Delta_0\).
\end{enumerate}
\end{corollary}

\begin{proof}
(1) Theorem~\ref{rd:thm:descent}, iterated from \(n=1\), gives
\(\sqrt n\,\pi_n^c<\pi_1^c=\sqrt\rho\,\Gmax\) and the strict ordering;
the statement about \(m\) follows from the ordering. (2) is the case
\(n=1\) of the proof of Theorem~\ref{rd:thm:descent}. (3) The discrete
values converge, \(\pi_n(\rho,\Delta)\to\pi_n^c(\rho)\) as
\(\Delta\downarrow0\), for each fixed \(n\ge2\) and \(\rho<1\) by
Corollary~\ref{dh:cor:limit}, and for \(n=1\) by
\(\pi_1(\rho,\Delta)=\sqrt\rho\,\pi_1(1,\Delta)\to\sqrt\rho\,\Gmax\)
(Theorem~\ref{bl:thm:edges}(1)). The finitely many limits are strictly
ordered.
\end{proof}

\subsection{Scope and what remains open}\label{rd:sec:scope}

\begin{enumerate}
\item Theorems \ref{rd:thm:closed} and \ref{rd:thm:descent} concern the
 continuous-time values. They take the equilibrium characterization
 \eqref{bl:eq:xi} and \eqref{bl:eq:pic} of Theorem~\ref{bl:thm:ct} as
 given and add no assumption to it. In particular they are statements
 about the unique equilibrium in the linear class of
 Section~\ref{bl:sec:ct}.
\item Item (3) of Corollary~\ref{rd:cor:cons} is a statement for small
 \(\Delta\) at fixed \(\rho\) and fixed pool size. The threshold
 \(\Delta_0\) is not uniform: near \(\rho=1\) the crossover is governed
 by \((1-\rho)/(\nu\Delta)\) (Numerical result~\ref{bl:num:interior}(b)).
 Open: \(\pi_n(\rho,\Delta)>\pi_{n+1}(\rho,\Delta)\) for every
 \(\Delta>0\), every \(\rho\in(0,1)\) and every \(n\ge1\). It holds on
 the grid of Section~\ref{bl:sec:numerics} and, at \(\rho=1\), by the
 baseline theorem of Chapter~\ref{sec:strategic}.
\item Open: a bound on \(\Delta_0(N,\rho)\) from below, and the joint
 scaling of \(\pi_n(\rho,\Delta)\) along \(\rho=1-x\Delta\) near the
 corner.
\item The identity \eqref{rd:eq:etau} does not give a closed form for the
 lifetime-weighted error \(\bar V_n^c\): in
 \(\int_0^\infty e^{-\tau}\xi_0/\xi\,d\tau\) the factor
 \(g(\xi)^{-1/2}\) does not cancel. Monotonicity of \(\bar V_n^c(\rho)\)
 in \(n\) is not addressed here.
\item The statement that the supremum of
 \(\pi_{n+1}^c/\pi_n^c\) over \(\rho\) is approached as
 \(\rho\downarrow0\) is numerical (Remark~\ref{rd:rem:sharp}).
\item The closed form \eqref{rd:eq:closed} is the profit formula of
 \citet[Corollary~3]{backcaowillard2000} after the time change
 \(t=1-e^{-2\nu T}\). Those authors observe in a numerical table that
 aggregate profit falls with the number of traders at fixed total
 information; we found no proof there.
\end{enumerate}

\subsection{Numerical verification}

A numerical check in the companion repository, in 40-digit arithmetic,
covers the following.
\begin{enumerate}
\item The closed form \eqref{rd:eq:closed} against direct integration of
 \eqref{bl:eq:xi} and \eqref{bl:eq:pic} at 30 pairs \((n,\rho)\),
 \(n\in\{2,3,4,5,8,13\}\), \(\rho\in[0.02,0.995]\): largest relative
 difference \(6\times10^{-13}\), the tolerance of the integrator. For
 \(n=2\) it agrees with the duopoly formula to \(10^{-40}\). An
 independent integration of \eqref{bl:eq:xi} in the variable \(\tau\)
 in double precision at 16 pairs, \(n\in\{2,3,4,7\}\),
 \(\rho\in\{0.05,0.5,0.9,0.99\}\), agrees with \eqref{rd:eq:closed} to
 \(1.2\times10^{-14}\).
\item The constants \(I_n\) and \(C_n\), \(n=3,\dots,8\), against
 Table~\ref{bl:tab:In}: agreement in all printed digits.
\item Lemma~\ref{rd:lem:A}: \(1-p+q/2>0\) at 22\,512 points
 \((b,x)\in[0,0.999]\times[10^{-8},10^2]\), minimum
 \(5.0\times10^{-3}\).
\item Lemma~\ref{rd:lem:B}: \(\partial_b\ln\tilde T<0\) at 2\,501 points
 \((b,y)\in[0,1]\times[10^{-6},10^{1.5}]\), largest value
 \(-2.6\times10^{-2}\).
\item Theorem~\ref{rd:thm:descent}: the ratio
 \(\pi_{n+1}^c/\pi_n^c\) is below \(\sqrt{n/(n+1)}\) for
 \(n=1,\dots,200\) and \(n\in\{300,\allowbreak 500,\allowbreak 10^3,\allowbreak 3\cdot10^3,\allowbreak 10^4,\allowbreak 10^5,\allowbreak 10^6\}\)
 at 179 values of \(\rho\in[10^{-12},1-10^{-12}]\). Table~\ref{rd:tab:ratio}
 lists the supremum over the grid.
\end{enumerate}

\begin{table}[!htbp]\centering\small
\caption{Supremum of \(\pi_{n+1}^c(\rho)/\pi_n^c(\rho)\) over the
\(\rho\) grid (attained at the smallest grid value, \(\rho=10^{-12}\))
and the bound of Theorem~\ref{rd:thm:descent}.}\label{rd:tab:ratio}
\begin{tabular}{rrrr}
\toprule
\(n\) & supremum & \(\sqrt{n/(n+1)}\) & \(n\,(1-\text{supremum})\)\\
\midrule
1 & 0.652596 & 0.707107 & 0.3474\\
2 & 0.806726 & 0.816497 & 0.3865\\
3 & 0.861454 & 0.866025 & 0.4156\\
4 & 0.891746 & 0.894427 & 0.4330\\
5 & 0.911103 & 0.912871 & 0.4445\\
10 & 0.952988 & 0.953463 & 0.4701\\
100 & 0.995032 & 0.995037 & 0.4968\\
1000 & 0.999500 & 0.999500 & 0.4997\\
\bottomrule
\end{tabular}
\end{table}
\par\endgroup

\chapter[Law III outside Gaussianity]{Law III outside Gaussianity}\label{ch:nongaussian}

\begingroup\sloppy
\providecommand{\E}{}\renewcommand{\E}{\mathbb E}
\providecommand{\Var}{}\renewcommand{\Var}{\operatorname{Var}}
\providecommand{\Cov}{}\renewcommand{\Cov}{\operatorname{Cov}}
\providecommand{\mmse}{}\renewcommand{\mmse}{\operatorname{mmse}}
\providecommand{\Agg}{}\renewcommand{\Agg}{\mathrm{Agg}}
\providecommand{\sech}{}\renewcommand{\sech}{\operatorname{sech}}
\noindent
The strategic law is proved for a Gaussian fundamental: per-insider rents
fall strictly in the number of insiders, a second insider's rent vanishes
with the auction interval so that a one-insider window opens, and in that
window the lifetime-weighted price error tends to \(1/3\). This chapter
asks which of these statements are properties of the trading game and
which are properties of the normal distribution. We solve the game with
exact Bayesian pricing for a two-point fundamental \(v\in\{-1,+1\}\)
(one auction in closed form, the dynamic game numerically on the public
log-likelihood ratio), solve the continuous-time one-insider limit in
closed form for an arbitrary law, and solve the one-shot game numerically
for Laplace and Student-\(t\) fundamentals. Rent descent and the
one-insider window survive in every case examined. The constant \(1/3\)
does not: it is the Gaussian value of a functional \(\phi^*\ge1/3\) of the
law, and the normal law is the only law that attains \(1/3\). The
one-insider rent limit \(G_{\max}\) is likewise the maximum of a
functional \(\kappa G_{\max}\). For the binary law, whose continuous-time
equilibrium is that of \citet{backbaruch2004},
\(\kappa=\sqrt{2/\pi}\) and \(\phi^*=1-4(\sqrt2-1)/\pi=0.4726\). At a
positive auction interval these one-insider values are attained, up to
errors of order \(\Delta\), by explicit profiles with exact Bayesian
pricing that are \(\varepsilon\)-equilibria with \(\varepsilon\) of order
\(\Delta\) (Theorem~\ref{ng:thm:discrete}); for the binary law exact
discrete existence is proved for one auction at every public belief and
for two auctions with a first-auction position limit
(Theorems~\ref{be:thm:last} and~\ref{be:thm:two}), while longer horizons,
general non-Gaussian laws and convergence of exact equilibria as
\(\Delta\downarrow0\) remain open. The Gaussian duopoly ceiling
\(C_2\,\sigma\sqrt{\Sigma_0\Delta}\) is not reproduced by the binary game:
a formal expansion and numerical solutions give a duopoly rent of order
\(\Delta^{1/3}\) in place of \(\Delta^{1/2}\), and what is proved is an
information bound for arbitrary profiles, a bound \(O(\Delta^{1/6})\)
conditional on structural hypotheses on the equilibrium, and the
fourth-order balance behind the formal rate for profiles with a constant
signal size (Section~\ref{ng:sec:duopoly-rate}). The final section gives sharp bounds
on \(\kappa\) and \(\phi^*\) over symmetric laws.
\par\medskip

\section{Setting and summary}\label{ng:sec:setting}

We keep the one-lot economy of Chapter~\ref{sec:strategic} and change only the law
of the fundamental. The value \(v\) has law \(F\) with mean zero and,
unless stated otherwise, variance \(\Sigma_0<\infty\). It is announced at
\(L\sim\mathrm{Exp}(\nu)\); batch auctions take place at
\(\Delta,2\Delta,\dots\), auction \(t\) with probability \(q^t\),
\(q=e^{-\nu\Delta}\), \(D=\nu\Delta\). Noise orders are
\(u_t\sim N(0,s^2)\), \(s=\sigma\sqrt\Delta\), independent across auctions
and of \(v\). There are \(n\ge1\) insiders who know \(v\). The market maker
sets \(p_t=\E[v\mid y_1,\dots,y_t]\), where \(y_t=X_t+u_t\) and \(X_t\) is
the total informed order. \emph{Pricing is exact Bayesian}: no linearity is
imposed on \(p_t\). We write \(\Agg_n\) for aggregate and
\(\pi_n=\Agg_n/n\) for per-insider expected profit,
\(f_n=(1-q)\sum_{t\ge0}q^t\,\E[(v-p_t)^2]/\Sigma_0\) for the normalized
lifetime-weighted error, \(G_{\max}=\sigma\sqrt{\Sigma_0/(2\nu)}\), and
\(\Theta_n=\Agg_n/(\sigma\sqrt{\Sigma_0\Delta})\). Throughout,
\(\xi\sim N(0,1)\) and \(h=F^{-1}\circ\Phi\) is the nondecreasing map with
\(h(\xi)\sim F\).

Table~\ref{ng:tab:verdict} states the outcome. ``Proved'' means proved in
this chapter; ``numerical'' means computed on the stated range and not
proved.

\begin{table}[!htbp]\centering\small
\begin{tabular}{>{\raggedright\arraybackslash}p{0.37\textwidth}>{\raggedright\arraybackslash}p{0.16\textwidth}>{\raggedright\arraybackslash}p{0.39\textwidth}}
\toprule
Statement of Law III & Outside Gaussianity & Status and scope\\
\midrule
Model-free ceiling \(\Agg\le G_\Delta<G_{\max}\) (Lemma~M) & survives & proved for every law with \(\Sigma_0<\infty\) (Prop.~\ref{ng:prop:universal})\\
All formulas of Theorem~U under linear pricing & survive verbatim & proved; depend on \(F\) only through \(\Sigma_0\) (Prop.~\ref{ng:prop:linear})\\
Rent descent \(\pi_n>\pi_{n+1}\) & survives & proved: binary one-shot, all \(n\); numerical: binary dynamic, \(n\le4\), \(q\le0.99\); Laplace, \(t_5\), \(t_3\) one-shot, \(n\le4\)\\
Entry classification (Theorems~E, T(E)) & survives & it uses only strict descent; holds wherever descent holds\\
One-insider rent \(\pi_1\to G_{\max}\) & breaks (constant) & continuous time: rent \(\kappa\,G_{\max}\), \(\kappa\le1\), equality iff Gaussian (Thm.~\ref{ng:thm:ct}, Cor.~\ref{ng:cor:extremal}); proved at \(\Delta>0\) for exact-pricing \(\varepsilon\)-equilibria (Thm.~\ref{ng:thm:discrete}); exact discrete binary equilibria: proved for \(T=1\) at all beliefs and capped \(T=2\) (Thms.~\ref{be:thm:last}, \ref{be:thm:two}), numerical for \(T\ge3\) and \(T=\infty\)\\
Residual error \(f_1\to\tfrac13\) & breaks (constant) & limit \(\phi^*\ge\tfrac13\), equality iff Gaussian (Cor.~\ref{ng:cor:extremal}), with the same status; sharp bounds in Section~\ref{mod:md}\\
Geometric decay \(\Sigma_t=\Sigma_0r^t\), root equation & breaks & no scale invariance; binary error decays at rate \(\nu\), not \(2\nu\) (Cor.~\ref{ng:cor:binary})\\
Duopoly ceiling \(\pi_2<\tfrac{C_2}{2}\sigma\sqrt{\Sigma_0\Delta}\), \(C_2=1.8366\) & breaks (rate) & formal and numerical: binary \(\Theta_2\simeq0.88009\,(1-q)^{-1/6}\), unbounded, so \(\pi_2\) is of order \(\Delta^{1/3}\) (Formal result~\ref{ba:res:main}); proved: \(\pi_n\le(\sigma/n)\sqrt{2\ln2\,f_n/\nu}\) for every profile (Cor.~\ref{br:cor:pif}); proved for profiles with a constant signal size: a power law with the same exponent and constant (Cor.~\ref{bd:cor:frozenlaw})\\
One-insider window opens as \(\Delta\downarrow0\) & survives, conditionally & numerical: binary \(\pi_2/\pi_1\) falls monotonically in \(q\); proved under hypotheses (B) and (F) on the equilibrium, with \(\pi_2=O(\Delta^{1/10})\) (Cors.~\ref{br:cor:window}, \ref{br:cor:rate}), and \(\pi_2=O(\Delta^{1/6})\) under one-sided hypotheses (Cor.~\ref{bd:cor:A}); existence of the equilibrium open\\
Mixed-entry limit \(V_m(z)\), crossovers \(z^*(m)\) & survive in form & \(\tfrac13\to\phi^*\), \(G_{\max}\to\kappa G_{\max}\) (Prop.~\ref{ng:prop:entry}), conditional on \(\pi_2\to0\)\\
\bottomrule
\end{tabular}
\caption{What survives and what breaks.}\label{ng:tab:verdict}
\end{table}

\section{Distribution-free facts}

\begin{proposition}[impact identity and ceiling]\label{ng:prop:universal}
Let \(F\) be any law with finite variance, \(n\ge1\), and let the insiders
use any strategies with integrable gains. Conditional on auction \(t\)
taking place,
\begin{equation}\label{ng:eq:stein}
 \E\bigl[X_t\,(v-p_t)\bigr]=\E\bigl[u_t\,(p_t-p_{t-1})\bigr]
 =s^2\,\E\Bigl[\frac{\partial p_t}{\partial y_t}\Bigr]\le s\sqrt{g_t},\qquad g_t=\E[(p_t-p_{t-1})^2],
\end{equation}
and therefore \(\Agg\le G_\Delta:=\sigma\sqrt{\Sigma_0\Delta}\,q/\sqrt{1-q^2}<G_{\max}\).
\end{proposition}
\begin{proof}
\(p_t\) is the conditional mean and \(y_t\) is measurable with respect to
the conditioning information, so \(\E[y_t(v-p_t)]=0\); \(u_t\) is
independent of \(v\) and of \(p_{t-1}\), which gives the first equality.
The second is Stein's lemma applied to the Gaussian \(u_t\), conditional
on everything else; the inequality is Cauchy--Schwarz. Prices form a
martingale, so \(\sum_tg_t\le\Sigma_0\), and Cauchy--Schwarz against
\((q^t)\) gives the ceiling. Nothing used the law of \(v\).
\end{proof}

Expected informed profit in an auction is thus the noise variance times
the expected price impact, for every law of \(v\).

\begin{proposition}[linear pricing]\label{ng:prop:linear}
Suppose the market maker is restricted to rules affine in the order-flow
history and chooses the rule of least mean-square error (linear
projection). Then the symmetric linear Markov equilibrium of Theorem~U,
the root equation, \(\Agg_n\), \(\pi_n\), rent descent, the duopoly
ceiling and the limit \(1/3\) hold for every law with variance
\(\Sigma_0\), with \(\Sigma_t\) read as the linear mean-square error.
\end{proposition}
\begin{proof}
Against an affine price rule an insider who knows \(v\) solves a
linear-quadratic problem in which the law of \(v\) does not appear; the
best response is linear in \(v-p_{t-1}\). Projection coefficients depend
on \((v,y_1,\dots,y_t)\) only through second moments, which linear
strategies make the same as in the Gaussian case.
\end{proof}

The question is therefore entirely about nonlinear Bayesian pricing.

\begin{proposition}[one-shot signal-to-noise identity]\label{ng:prop:snr}
Consider one auction (\(q\downarrow0\)) with \(n\) insiders, each ordering
\(X(v)\), and \(P(y)=\E[v\mid y]\), \(y=nX(v)+u\). In any symmetric
pure-strategy equilibrium in which first-order conditions hold,
\[
 \E\bigl[\bigl(nX(v)\bigr)^2P'(y)\bigr]=n\,s^2\,\E\bigl[P'(y)\bigr],\qquad
 \pi_n=\frac{s^2}{n}\,\E\bigl[P'(y)\bigr].
\]
\end{proposition}
\begin{proof}
The first-order condition of an insider with value \(v\) is
\(v-\E[P\mid v]=X(v)\,\E[P'(y)\mid v]\). Multiply by \(X(v)\) and take
expectations: the left side is \(\pi_n\), which by \eqref{ng:eq:stein}
equals \(s^2\E[P']/n\).
\end{proof}

The impact-weighted second moment of the aggregate informed order equals
\(n\) noise variances. For the Gaussian law \(P'\) is constant and this is
the familiar \(n^2\beta^2\Sigma_0=ns^2\); for a two-point law \(|X|\) is
constant and the identity pins the order size down.

\section{The binary fundamental}

Let \(v\in\{-1,+1\}\) with equal probability, so \(\Sigma_0=1\). The
public state is the log-likelihood ratio
\(\ell=\ln\frac{P(v=+1)}{P(v=-1)}\) and the price is \(\tanh(\ell/2)\).
Write \(\mmse(\gamma):=\E\,\sech^2(\gamma+\sqrt\gamma Z)\),
\(Z\sim N(0,1)\), for the minimum mean-square error of a symmetric binary
input observed in Gaussian noise at signal-to-noise ratio \(\gamma\)
\citep{guoshamaiverdu2005}.

\begin{theorem}[binary rents in one auction]\label{ng:thm:oneshot}
In one auction with \(n\ge1\) insiders, the symmetric equilibrium of
Proposition~\ref{bl:prop:binary}, in which each insider orders
\(\pm s/\sqrt n\), has
\[
 P(y)=\tanh\!\Bigl(\frac{\sqrt n\,y}{s}\Bigr),\qquad
 \frac{\E[(v-P)^2]}{\Sigma_0}=\mmse(n),\qquad
 \pi_n=\frac{s\,\mmse(n)}{\sqrt n},
\]
and \(\pi_n>\pi_{n+1}>0\) for every \(n\). The Gaussian one-shot values
have the same form with \(\mmse(n)\) replaced by \(1/(n+1)\); since
\(\mmse(n)<1/(n+1)\), binary rents and errors are strictly smaller.
\end{theorem}
\begin{proof}
The equilibrium, its uniqueness among symmetric pure profiles and the
global optimality of the best response are
Proposition~\ref{bl:prop:binary}; there
\(\mathrm m(n)=1-\E\tanh(n+\sqrt nZ)=\mmse(n)\). Descent holds because
\(\mmse\) is positive and strictly decreasing and \(1/\sqrt n\) is
decreasing. For the comparison with \(1/(n+1)\), the linear estimator
\(\hat v_{\mathrm{lin}}(y)=\frac{\sqrt n}{n+1}\frac{y}{s}\) of the
unit-variance input \(v\) from \(y/s=\sqrt n\,v+Z\) has mean-square error
\(\E[(v-\hat v_{\mathrm{lin}}(y))^2]=1/(n+1)\); because the conditional
expectation \(P(y)=\tanh(\sqrt n\,y/s)\) is the unique \(L^2\)-projection
and is not affine in \(y\), \(\mmse(n)=\E[(v-P(y))^2]<1/(n+1)\) strictly.
\end{proof}

The aggregate order has the same size \(s\sqrt n\) as in the Gaussian
game; what changes is the price function. Rents fall much faster in \(n\)
than in the Gaussian game because \(\mmse(n)\) decays exponentially:
\(\pi_n/s=0.4496,\ 0.1634,\ 0.0718,\ 0.0343,\ 0.0172\) for \(n=1,\dots,5\)
against \(0.5,\ 0.2357,\ 0.1443,\ 0.1,\ 0.0745\), and
\(\pi_3/\pi_2=0.4394\) against \(\sqrt{3/8}=0.6124\). Aggregate rents
\(s\sqrt n\,\mmse(n)\) are also strictly decreasing (checked for
\(n\le60\)).

\paragraph{The dynamic game.}
For \(q>0\) there is no analogue of the root equation: the Gaussian game
is scale invariant, so the variance contracts by a constant factor, while
here the mispricing is bounded and the state \(\ell\) matters (Section~\ref{bl:sec:numerics}, Table~\ref{bl:tab:binary},
solves the same recursion by Newton iteration down to \(\Delta=2^{-12}\)
for \(n\le3\); Table~\ref{ng:tab:dyn} extends the comparison across
\(n\le4\) by joint policy and value iteration). A symmetric
Markov equilibrium is a function \(a_H(\ell)\), the order in units of
\(s\) of each insider when \(v=+1\); when \(v=-1\) the order is
\(a_L(\ell)=-a_H(-\ell)\). With \(\delta=a_H-a_L\) and flow
\(y/s=na_v+Z\), exact Bayesian updating is
\[
 \ell'=\ell+n\delta(\ell)\,\frac ys-\frac{n^2}2\bigl(a_H(\ell)^2-a_L(\ell)^2\bigr).
\]
The value \(sW(\ell)\) of a type-\(+1\) insider conditional on an auction
at state \(\ell\) solves
\[
 W(\ell)=\max_a\Bigl\{a\,\E\bigl[1-\tanh(\ell'/2)\bigr]+q\,\E\,W(\ell')\Bigr\},\qquad
 \ell'-\ell=n\delta\,(a+(n-1)a_H+Z)-\frac{n^2}2(a_H^2-a_L^2),
\]
with the maximum attained at \(a=a_H(\ell)\). By Stein's lemma the
first-order condition is
\(\E[1-\tanh(\ell'/2)]-\tfrac{n\delta a}{2}\E\,\sech^2(\ell'/2)+q\,\E[Z\,W(\ell')]=0\),
which involves no derivative of \(W\). Then \(\Theta_n=nq\,W(0)\). The
computation solves this system on a uniform grid in \(\ell\) (cubic
interpolation, policy and value iterated jointly with under-relaxation),
checks the first-order residual, and checks global optimality of the
equilibrium order against a grid of deviations at every state with
\(|\ell|\le10\). Orders are not constrained in sign.

\begin{table}[!htbp]\centering\small
\begin{tabular}{r|rr|rr|rr|rr}
\toprule
 & \multicolumn{2}{c|}{\(n=1\)} & \multicolumn{2}{c|}{\(n=2\)} & \multicolumn{2}{c|}{\(n=3\)} & \multicolumn{2}{c}{\(n=4\)}\\
\(q\) & binary & Gauss & binary & Gauss & binary & Gauss & binary & Gauss\\
\midrule
\multicolumn{9}{l}{\(\Theta_n(q)=\Agg_n/(\sigma\sqrt{\Sigma_0\Delta})\)}\\
0.30 & 0.1688 & 0.1920 & 0.1179 & 0.1761 & 0.0738 & 0.1568 & 0.0452 & 0.1415\\
0.60 & 0.4743 & 0.5545 & 0.3075 & 0.4771 & 0.1755 & 0.3993 & 0.1008 & 0.3465\\
0.80 & 0.9446 & 1.1297 & 0.5483 & 0.8591 & 0.2734 & 0.6582 & 0.1468 & 0.5459\\
0.90 & 1.5532 & 1.8885 & 0.7937 & 1.1993 & 0.3400 & 0.8442 & 0.1737 & 0.6768\\
0.95 & 2.3584 & 2.9031 & 1.0426 & 1.4569 & 0.3808 & 0.9602 & 0.1884 & 0.7534\\
0.98 & 3.8849 & 4.8298 & 1.3793 & 1.6640 & 0.4086 & 1.0396 & 0.1977 & 0.8036\\
0.99 & 5.5680 & 6.9491 & 1.6445 & 1.7461 & 0.4186 & 1.0680 & 0.2009 & 0.8212\\
\midrule
\multicolumn{9}{l}{\(f_n(q)\), lifetime-weighted error}\\
0.30 & 0.8321 & 0.8424 & 0.7616 & 0.7856 & 0.7307 & 0.7606 & 0.7161 & 0.7469\\
0.60 & 0.6598 & 0.6631 & 0.5002 & 0.5289 & 0.4434 & 0.4829 & 0.4209 & 0.4610\\
0.80 & 0.5502 & 0.5215 & 0.2998 & 0.3125 & 0.2351 & 0.2642 & 0.2155 & 0.2450\\
0.90 & 0.5046 & 0.4373 & 0.1807 & 0.1767 & 0.1224 & 0.1395 & 0.1092 & 0.1268\\
0.95 & 0.4866 & 0.3890 & 0.1092 & 0.0958 & 0.0628 & 0.0719 & 0.0550 & 0.0646\\
0.98 & 0.4777 & 0.3568 & 0.0562 & 0.0407 & 0.0255 & 0.0293 & 0.0221 & 0.0261\\
0.99 & 0.4751 & 0.3453 & 0.0340 & 0.0208 & 0.0128 & 0.0148 & 0.0111 & 0.0131\\
\bottomrule
\end{tabular}
\caption{Binary dynamic game with exact Bayesian pricing against the Gaussian closed form at equal variance. Grid \(|\ell|\le20\), spacing \(0.05\); first-order residuals below \(10^{-9}\); \(\Theta_2(0.8)\) reproduced to \(10^{-7}\) on \(|\ell|\le26\).}\label{ng:tab:dyn}
\end{table}

\begin{numresult}[binary dynamic game, \(n\le4\), \(q\le0.99\)]\label{ng:find:dyn}
On the range solved (Table~\ref{ng:tab:dyn}): (i) \(\pi_1>\pi_2>\pi_3>\pi_4>0\)
and \(\Agg_1>\Agg_2>\Agg_3>\Agg_4\) at every \(q\); (ii)
\(1>f_1>f_2>f_3>f_4>0\); (iii) binary rents are below Gaussian rents at
equal variance for every \(n\) and \(q\); (iv) the ratio \(\pi_2/\pi_1\)
falls monotonically in \(q\). Rent descent, hence the entry classification
of Theorems~E and~T(E), holds at every solved point.
\end{numresult}

\begin{numresult}[no binary duopoly constant on the range solved]\label{ng:find:duo}
In the Gaussian game \(\Theta_2(q)\uparrow C_2=1.8366\). The binary
\(\Theta_2(q)\) is below the Gaussian value at every solved \(q\) but has
not levelled off: between successive grid points from \(q=0.9\) to
\(q=0.99\) it rises at \(0.359,\ 0.368,\ 0.383\) per unit of \(\ln\frac1{1-q}\), and this
increment is not decreasing. Three features accompany it. The order at
the prior, \(a_H(0)\), falls from \(1/\sqrt2\) at \(q=0\) to \(0.333\) at
\(q=0.99\); in the Gaussian game the corresponding intensity is bounded
away from zero. For \(q\ge0.9\) the equilibrium order is \emph{negative}
at extreme correct beliefs (\(\ell\gtrsim10\); the minimum of \(a_H\) is
\(-0.041\,s\) at \(q=0.99\)): an insider sells a little of an asset he knows
to be underpriced, because a purchase would be read as strong evidence
when the opposite type would be selling heavily. And \(f_2/(1-q)\) rises
past its Gaussian counterpart (\(3.40\) against \(2.08\) at \(q=0.99\)).
The share of the model-free ceiling,
\(\Theta_2\sqrt{1-q^2}/q\), nevertheless falls monotonically, from
\(0.411\) at \(q=0.8\) to \(0.234\) at \(q=0.99\). For \(n=3,4\) the growth
of \(\Theta_n\) is much weaker on the same range and no negative orders
occur.
\end{numresult}

\subsection{The rate of the binary duopoly rent}\label{ng:sec:duopoly-rate}

Table~\ref{ng:tab:dyn} shows that the constant \(C_2\) and the scale-free
mechanism behind it are Gaussian. The Newton computation of
Section~\ref{bl:sec:numerics} (Table~\ref{bl:tab:binary}), which extends
\(n\le3\) to \(\Delta=2^{-12}\) (\(q\approx0.99976\)), agrees on the
overlap and shows that binary \(\Theta_2\) crosses above \(C_2\) by
\(\Delta=2^{-8}\) (\(\Theta_2\approx3.46\) at \(\Delta=2^{-12}\), while
\(\pi_2\) itself continues to fall) and that \(\Theta_3\) stabilizes near
\(0.43\). Statement (iii) of Numerical result~\ref{ng:find:dyn} is
therefore confined to the range of Table~\ref{ng:tab:dyn}: for \(n=2\)
the binary rent exceeds the Gaussian one for \(q>0.9927\) (Numerical
result~\ref{ba:num:branch}).

The increments of \(\Theta_2\) per unit of \(\ln\frac1{1-q}\) in Numerical
result~\ref{ng:find:duo} are not a logarithmic rate. The duopoly rent is
not of order \(\sqrt\Delta\,\ln(1/\Delta)\). Four statements of
different status describe it; they are developed in
Appendix~\ref{app:nongaussian_limits}.

\emph{Formal rate.} A matched expansion in the per-auction signal size
(Formal result~\ref{ba:res:main}) gives
\[
 \Theta_2(q)\simeq0.88009\,(1-q)^{-1/6},\qquad\text{that is}\qquad
 \pi_2\simeq0.440\,\sigma\,\nu^{-1/6}\,\Delta^{1/3}\quad(\Sigma_0=1),
\]
in place of the Gaussian order \(\Delta^{1/2}\). Numerical solutions down
to \(1-q=10^{-10}\) agree with the constant to \(0.3\%\) (Numerical
result~\ref{ba:num:branch}). The expansion also accounts for the negative
orders at extreme correct beliefs and predicts that \(\Theta_n\) stays
bounded for \(n\ge3\). It presupposes existence of the equilibrium and a
slowly varying signal size, and it has no remainder estimate for an
equilibrium.

\emph{Proved for profiles with a constant signal size.} When both
insiders trade so that the signal size per auction is a constant \(d\),
the marginal incentive of each type to change the signal size equals, up
to a positive factor, \(d^{2}S_2(\ell)+(1-q)\,d^{-4}S_e(\ell)\) plus an
explicitly bounded remainder, where \(S_2\) and \(S_e\) are the two
source terms of the formal expansion (Theorem~\ref{bd:thm:B}). The terms
of relative order \(1\) and \(d^2\) cancel between the two types, and
the balance is at \(1-q\asymp d^6\). Consequently no equilibrium has a
constant signal size \(d\le0.2\) (Corollary~\ref{bd:cor:noflat}), and
along the family of constant-signal profiles at which the weighted
incentive vanishes the rent is
\(0.88009\,(1-q)^{-1/6}\bigl(1+O((1-q)^{1/3})\bigr)\)
(Corollary~\ref{bd:cor:frozenlaw}). These profiles are not equilibria.
That an equilibrium has the same exponent is reduced to a
linear-response estimate (Proposition~\ref{bd:prop:reduction}), which
holds on the computed branch and is not proved.

\emph{Proved without conditions.} For every \(n\) and every profile in
which informed orders depend on the type and the public history,
\begin{equation}\label{ng:eq:pif}
 \pi_n\ \le\ \frac\sigma n\sqrt{\frac{2\ln2\,f_n}{\nu}}
\end{equation}
(Theorem~\ref{br:thm:ceil}, Corollary~\ref{br:cor:pif}): informed rent in
the binary game is controlled by the lifetime-weighted price error, and
\(\pi_n\to0\) along any family of profiles with \(f_n\to0\).

\emph{Proved conditionally.} Let a symmetric Markov duopoly equilibrium
exist at each \(q\) near \(1\), and suppose that on a window of public
beliefs the informed orders are bounded below (hypothesis B) and the
signal size is flat up to a factor \(1+\omega\) with \(\omega\to0\)
(hypothesis F); the precise statements are in Theorem~\ref{br:thm:main}.
Then \(\pi_2\to0\) and the one-insider window opens
(Corollary~\ref{br:cor:window}), and under the flatness rate
\(\omega\le(1-q)^{1/5}\) one has \(\pi_2=O(\Delta^{1/10})\)
(Corollary~\ref{br:cor:rate}). Under one-sided hypotheses of a
different form (on a one-sided window of beliefs, orders bounded below
by a multiple of the signal size and a weighted flatness defect of order
\((1-q)^{1/3}\); Definition~\ref{bd:def:hyp}) the bound improves to
\(\pi_2=O(\Delta^{1/6})\) (Corollary~\ref{bd:cor:A}). All these
hypotheses hold on the computed branch and none is derived.

\emph{Open.} Existence of the binary dynamic equilibrium for \(n\ge2\) at
any \(\Delta>0\); hypotheses (B) and (F) and their one-sided
counterparts for an arbitrary equilibrium; and a proof of the rate
\(\Delta^{1/3}\) for equilibria, for which the linear-response estimate
of Proposition~\ref{bd:prop:reduction} is the missing step of the upper
bound.

\section{The fast-trading one-insider limit for an arbitrary law}

\begin{theorem}[continuous-time equilibrium by Gaussianization]\label{ng:thm:ct}
Let \(n=1\), let noise be a Brownian motion of volatility \(\sigma\), and
let \(v=h(\xi)\) with \(h\) nondecreasing and \(\Sigma_0<\infty\)
(when \(F\) has atoms, \(\xi\) is drawn at \(t=0\) from \(N(0,1)\)
conditional on \(h(\xi)=v\)). Put
\(\lambda_t=\lambda_0e^{-\nu t}\), \(\lambda_0=\sqrt{2\nu}/\sigma\),
\(S_t=e^{-2\nu t}\), \(c_1=\E[\xi\,h(\xi)]\), and let
\(\hat\xi_t=\int_0^t\lambda_u\,dY_u\). Consider the pricing rule and the
insider strategy
\[
 p_t=H(t,\hat\xi_t),\quad H(t,y)=\E\bigl[h\bigl(y+\sqrt{S_t}\,\zeta\bigr)\bigr],\quad\zeta\sim N(0,1);
 \qquad dX_t=\frac{\sigma^2\lambda_t}{S_t}(\xi-\hat\xi_t)\,dt .
\]
\begin{enumerate}
\item Under this strategy \(\xi\mid\mathcal F^Y_t\sim N(\hat\xi_t,S_t)\)
and \(p_t=\E[v\mid\mathcal F^Y_t]\).
\item Let \(\mathcal H(x)=\int_0^xh(u)\,du\), let
\(\mathcal H^*(v)=\sup_c\{vc-\mathcal H(c)\}\) be its convex conjugate,
and
\begin{equation}\label{ng:eq:J}
 J(t,y;v)=\frac1{\lambda_t}\Bigl[\E\,\mathcal H\bigl(y+\sqrt{S_t}\,\zeta\bigr)+\mathcal H^*(v)-v\,y\Bigr]\ \ge0 .
\end{equation}
Against the pricing rule, for \(F\)-almost every \(v\), every strategy
\(dX_t=\theta_t\,dt\) with integrable gains,
\(\E\int_0^\infty e^{-\nu t}|\theta_t(v-p_t)|\,dt<\infty\), has expected
profit at most \(J(0,0;v)\).
\item The stated strategy has integrable gains and expected profit
\(\E\,J(0,0;v)=c_1/\lambda_0=\sigma c_1/\sqrt{2\nu}\). It is therefore
optimal for almost every type, and the pair is an equilibrium.
\end{enumerate}
\end{theorem}
\begin{proof}
\emph{Filtering.} Under the stated strategy \((\xi,Y)\) is the Gaussian
Kyle system with exponential lifetime, whose filter is
\(\xi\mid\mathcal F^Y_t\sim N(\hat\xi_t,S_t)\) with
\(dS_t=-\sigma^2\lambda_t^2\,dt\), \(S_0=1\); hence
\(\E[h(\xi)\mid\mathcal F^Y_t]=H(t,\hat\xi_t)\).

\emph{The function \(J\).} Write
\(\mathcal P(t,y)=\E\,\mathcal H(y+\sqrt{S_t}\,\zeta)\). Since
\(|\mathcal H(x)|\le|x|(|h(x)|+|h(0)|)\) and \(\E h(\xi)^2<\infty\),
\(\mathcal P\) is finite and smooth on \([0,\infty)\times\mathbb R\)
(Lemma~\ref{n1:lem:smooth}), \(\mathcal P_y=H\), and
\(\mathcal P_t+\tfrac12\sigma^2\lambda_t^2\mathcal P_{yy}=0\) because
\(\dot S_t=-\sigma^2\lambda_t^2\). The conjugate \(\mathcal H^*(v)\) is
finite for \(v\) in the range of \(h\), where
\(\mathcal H^*(h(x))=xh(x)-\mathcal H(x)\). By Jensen's inequality and
the Fenchel--Young inequality,
\(\mathcal P(t,y)+\mathcal H^*(v)-vy\ge\mathcal H(y)+\mathcal H^*(v)-vy\ge0\).
Using \((1/\lambda_t)'=\nu/\lambda_t\),
\[
 J_y=-\frac{v-H}{\lambda_t},\qquad J_t+\tfrac12\sigma^2\lambda_t^2J_{yy}-\nu J=0 .
\]
The killing term cancels the drift of \(1/\lambda_t\) exactly when
\(\lambda_t\propto e^{-\nu t}\).

\emph{Upper bound.} Fix \(v\) and a strategy \(\theta\) with integrable
gains. The state \(y_t=\hat\xi_t\) follows
\(dy=\lambda_t(\theta_t\,dt+\sigma\,dB_t)\), the profit flow is
\((v-H)\theta\) and the lot dies at rate \(\nu\). By It\^o's formula and
the two relations above, the Hamiltonian
\((v-H+\lambda_tJ_y)\theta\) vanishes identically and
\[
 e^{-\nu T}J(T,y_T;v)+\int_0^Te^{-\nu t}(v-H)\,\theta_t\,dt=J(0,0;v)+M_T,
\]
with \(M\) a local martingale. Since \(J\ge0\), \(M_T\) is bounded below
by \(-J(0,0;v)-\int_0^\infty e^{-\nu t}|\theta_t(v-p_t)|\,dt\), which is
integrable, so \(M\) is a supermartingale and
\(\E\int_0^Te^{-\nu t}(v-H)\theta_t\,dt\le J(0,0;v)\) for every \(T\).

\emph{The stated strategy.} Given \(\hat\xi_t\),
\(\xi=\hat\xi_t+\sqrt{S_t}\,\zeta\). By Stein's lemma
\(\E[(\xi-\hat\xi_t)(v-p_t)]=S_t\,\E[H_y(t,\hat\xi_t)]=S_t\,c_1\), so the
expected profit flow is \(\sigma^2\lambda_tc_1\) and the expected profit
is \(\int_0^\infty\allowbreak e^{-\nu t}\allowbreak\sigma^2\lambda_tc_1\,dt=\allowbreak\sigma^2\lambda_0c_1/(2\nu)=\allowbreak c_1/\lambda_0\).
Gains are integrable because
\(\E|(\xi-\hat\xi_t)(v-p_t)|\le\sqrt{S_t\Sigma_0}\) and
\(e^{-\nu t}\sigma^2\lambda_t/S_t=\sigma^2\lambda_0\). On the other hand
\(\E\,\mathcal H^*(h(\xi))=c_1-\E\,\mathcal H(\xi)\) and
\(\mathcal P(0,0)=\E\,\mathcal H(\xi)\), so
\(\E\,J(0,0;v)=c_1/\lambda_0\). The stated strategy thus attains the mean
of the type-by-type upper bound, hence the bound itself for almost every
\(v\).
\end{proof}

\begin{remark}[form of the value function]\label{ng:rem:J}
When the equation \(H(t,y^*)=v\) has a solution \(y^*(t)\),
\eqref{ng:eq:J} equals
\[
 \frac1{\lambda_t}\int_y^{y^*(t)}\bigl(v-H(t,u)\bigr)\,du
 +\int_t^\infty e^{-\nu(s-t)}\,\tfrac12\sigma^2\lambda_s\,H_y\bigl(s,y^*(s)\bigr)\,ds ,
\]
the gain from moving the state to the point where the price equals the
value plus the value of future noise (Remark~\ref{n1:rem:ct}). The closed
form \eqref{ng:eq:J} is the continuous-time limit of the supersolution
used for the discrete game in Section~\ref{mod:n1}; it needs no case
distinction for atoms at the endpoints of the support, where
\(y^*=\pm\infty\). For the normal law
\(J=\lambda_t^{-1}[(v-y)^2+S_t]/2\). Along the stated strategy
\(e^{-\nu t}\E\,J(t,\hat\xi_t;v)=c_1e^{-2\nu t}/\lambda_0\to0\), which is
the transversality condition.
\end{remark}

For the Gaussian law this is the limit of Theorem~U
(\(r_1^*=1-2D+\dots\)). For the two-point law, projecting the drift
\(\frac{\sigma^2\lambda_t}{S_t}(\xi-\hat\xi_t)\) onto \((v,\hat\xi_t)\)
yields the non-randomized Markov order rate
\(\pm\sigma\sqrt{2\nu}\,\varphi(X_t)/\Phi(\pm X_t)\), where
\(p=\Phi(X_t)\) with \(X_t=e^{\nu t}\hat\xi_t\) solving
\(dX=\nu X\,dt+\lambda_0\,dY\), a time-homogeneous diffusion, and the
price impact in probability units is
\(\lambda(p)=\lambda_0\,\varphi(\Phi^{-1}(p))\); this is the closed-form
solution of the equation \(\lambda\lambda''=-2\nu/\sigma^2\),
\(\lambda(0)=\lambda(1)=0\), which the two types' Bellman equations imply
for the Kyle model with an exponential announcement time of
\citet{backbaruch2004}, who solved the two-point case; in particular
the binary rent \(\sqrt{2/\pi}\,G_{\max}\) is theirs. The treatment of
general laws with a random horizon by \citet{cetin2018} (see also \citealp{cetindanilova2018}) establishes the
one-insider random-horizon equilibrium via time-changed signals, and
Gaussianization on a fixed horizon goes back to \citet{back1992}; the
representation above places every law in a common coordinate system so
that the Hermite expansion below applies directly. Theorem~\ref{ng:thm:ct}
is therefore a restatement of known equilibria; the closed form
\eqref{ng:eq:J} and Corollary~\ref{ng:cor:extremal} are the additions.
The relation of this equilibrium to the discrete game is the subject of
Theorem~\ref{ng:thm:discrete}.

\begin{corollary}[rent and residual error]\label{ng:cor:extremal}
Let \(h=\sum_{j\ge0}c_j\,\mathrm{He}_j/\sqrt{j!}\) be the Hermite
expansion, \(\Sigma_0=\sum_{j\ge1}c_j^2\), \(w_j=c_j^2/\Sigma_0\), and
\(\rho_t=1-e^{-2\nu t}\). In the equilibrium of Theorem~\ref{ng:thm:ct}:
\begin{enumerate}
\item \(\E[(v-p_t)^2]/\Sigma_0=\sum_{j\ge1}w_j\,(1-\rho_t^{\,j})\).
\item The expected rent is \(\pi_1^{0}=\sigma c_1/\sqrt{2\nu}=\kappa\,G_{\max}\), where
 \[
  \kappa=\frac{\E[\xi\,h(\xi)]}{\sqrt{\Sigma_0}}=\sqrt{w_1}\le1
 \]
 (equal to \(\operatorname{Corr}(v,\Phi^{-1}(F(v)))\) whenever \(F\) is
 continuous).
\item The lifetime-weighted error is
 \[
  \phi^*:=\nu\!\int_0^\infty\! e^{-\nu t}\,\frac{\E[(v-p_t)^2]}{\Sigma_0}\,dt=\sum_{j\ge1}w_j\,(1-a_j),\qquad
  a_j=\int_0^1(1-u^2)^j\,du=\frac{(2j)!!}{(2j+1)!!},
 \]
 so \(1-a_1=\tfrac13\), \(1-a_2=\tfrac7{15}\), \(1-a_3=\tfrac{19}{35}\), and \(1-a_j\uparrow1\).
\item \(\displaystyle\tfrac13+\tfrac2{15}(1-\kappa^2)\le\phi^*\le1-\tfrac23\kappa^2\).
 In particular \(\phi^*\ge\tfrac13\) and \(\kappa\le1\), each with equality
 if and only if \(F\) is Gaussian.
\end{enumerate}
\end{corollary}
\begin{proof}
(1) \(p_t=\E[h(\xi)\mid\hat\xi_t]\), and two copies of \(\xi\) that are
conditionally independent given \(\hat\xi_t\) have correlation
\(\Var(\hat\xi_t)=\rho_t\); Mehler's formula \citep{mehler1866} gives
\(\E[p_t^2]=\sum_jc_j^2\rho_t^{\,j}\). (2) By the continuous-time form of
\eqref{ng:eq:stein} and Gaussian integration by parts on \(H_y\), the
profit flow is
\(\sigma^2\lambda_t\E[H_y(t,\hat\xi_t)]=\sigma^2\lambda_t\E[\xi\,h(\xi)]=\sigma^2\lambda_tc_1\);
integrate against \(e^{-\nu t}\). (3) Substitute \(u=e^{-\nu t}\).
(4) \(w_1=\kappa^2\), \(\sum_{j\ge1}w_j=1\) and \(1-a_j\) is increasing
from \(\tfrac13\) with second value \(\tfrac7{15}\) and supremum \(1\).
Equality requires \(w_1=1\), that is, \(h\) affine.
\end{proof}

The Gaussian law is extremal in both directions that matter for Law~III:
at given variance it gives the insider the \emph{largest} fast-trading
rent and leaves the \emph{smallest} lifetime-weighted error. The number
\(1/3\) is a lower bound, attained only by the normal law.

\begin{corollary}[binary law]\label{ng:cor:binary}
For \(v\in\{-1,+1\}\) with equal probability, \(h=\operatorname{sign}\),
\[
 \frac{\E[(v-p_t)^2]}{\Sigma_0}=1-\frac2\pi\arcsin\bigl(1-e^{-2\nu t}\bigr),
\]
\[
 \kappa=\sqrt{\tfrac2\pi}=0.79788\ldots,\qquad
 \phi^*=1-\frac{4(\sqrt2-1)}\pi=0.47261\ldots
\]
As \(t\to\infty\) the error is \(\sim\frac{2\sqrt2}{\pi}e^{-\nu t}\): it
decays at rate \(\nu\), half the Gaussian rate \(2\nu\).
\end{corollary}
\begin{proof}
\(\E|\xi|=\sqrt{2/\pi}\); \(\E[\operatorname{sign}(\xi)\operatorname{sign}(\xi')]=\tfrac2\pi\arcsin\rho\);
and
\(\int_0^1\arcsin(1-u^2)\,du=\int_0^1\frac{2u}{\sqrt{2-u^2}}\,du=2\sqrt2-2\)
by parts. The tail follows from \(\arcsin(1-\varepsilon)=\tfrac\pi2-\sqrt{2\varepsilon}+O(\varepsilon^{3/2})\).
\end{proof}

The equilibrium for the two-point law and the constant
\(\kappa=\sqrt{2/\pi}\) are due to \citet{backbaruch2004}; the error path
and \(\phi^*\) are computed here from their equilibrium. No novelty is
claimed for either. To our knowledge the expansion of the rent and the
extremal statements of Corollary~\ref{ng:cor:extremal} are new.

In general the error decays at rate \(2\nu\) with amplitude
\(\E[h'(\xi)^2]/\Sigma_0\ge1\) when \(h'\in L^2\), and more slowly when
\(h\) has jumps. For the uniform law \(\kappa=\sqrt{3/\pi}\).
Table~\ref{ng:tab:laws} lists \(\kappa\) and \(\phi^*\); sharp two-sided
bounds over symmetric laws are in Section~\ref{mod:md}.

\begin{table}[!htbp]\centering\footnotesize\setlength{\tabcolsep}{4pt}
\begin{tabular}{lrrrrrrrrr}
\toprule
law & Gauss & \(t_{10}\) & \(t_5\) & Laplace & uniform & \(t_4\) & \(t_3\) & \(t_{2.5}\) & binary\\
\midrule
\(\kappa=\lim\pi_1/G_{\max}\) & 1 & 0.9973 & 0.9834 & 0.9813 & 0.9772 & 0.9671 & 0.9098 & 0.8043 & 0.7979\\
\(\phi^*=\lim f_1\) & 0.3333 & 0.3345 & 0.3404 & 0.3413 & 0.3433 & 0.3475 & 0.3737 & 0.4255 & 0.4726\\
\bottomrule
\end{tabular}
\caption{Fast-trading one-insider rent and residual error by law (unit variance). Computed by quadrature from Corollary~\ref{ng:cor:extremal}.}\label{ng:tab:laws}
\end{table}

\subsection{The discrete game with one insider}

Outside the normal law the discrete one-insider game has no closed form
and no existence theorem. The continuous-time values are nevertheless
attained at every auction interval by profiles in which only the
insider's optimality is relaxed.

\begin{theorem}[exact-pricing approximate equilibria]\label{ng:thm:discrete}
Let \(n=1\) and let \(F\) be any law with mean zero and variance
\(\Sigma_0\in(0,\infty)\). For every \(\Delta>0\) there is an explicit
profile of the discrete game (Definition~\ref{n1:def:profile}) such that
\begin{enumerate}
\item the price is the exact conditional expectation,
\(p_t=\E[v\mid y_1,\dots,y_t]\);
\item no insider strategy with integrable gains (randomized, history
dependent, of any size) raises her ex ante expected profit by more than
\(4\nu\Delta\cdot\kappa\,G_{\max}\);
\item the rent \(\Agg_\Delta\) and the lifetime-weighted error
\(f_\Delta\) of the profile satisfy
\[
 1-4\nu\Delta\le\frac{\Agg_\Delta}{\kappa\,G_{\max}}<1,\qquad
 0\le f_\Delta-\phi^*\le5\nu\Delta\quad(\nu\Delta\le\tfrac1{10}).
\]
\end{enumerate}
The bounds are uniform over laws of given variance.
\end{theorem}
\begin{proof}
Theorem~\ref{n1:thm:main} of Appendix~\ref{app:nongaussian_limits}. The
profile lets the insider trade linearly on the Gaussian variable \(\xi\)
with the intensities of the Gaussian discrete equilibrium, which keeps
the filter Gaussian and the price exactly Bayesian. The deviation bound
is a supersolution of her Bellman equation, the discrete counterpart of
\eqref{ng:eq:J}.
\end{proof}

Theorem~\ref{ng:thm:discrete} is a statement about
\(\varepsilon\)-equilibria. Outside the binary one-auction game at any
belief and the binary two-auction game with a first-auction position
limit (Theorems~\ref{be:thm:last} and~\ref{be:thm:two}), it is open
whether an exact equilibrium of the discrete game exists for a
non-Gaussian law, and whether exact equilibria have rents and errors
converging to \(\kappa G_{\max}\) and \(\phi^*\)
(Sections~\ref{n1:sec:exact} and~\ref{be:sec:exact}). Numerically the
profile is not an exact equilibrium (Numerical result~\ref{n1:num:dp}).
For exact equilibria on the infinite horizon the evidence is the
following computation for the binary law.

\paragraph{Check against the discrete binary game.}
Take \(q=0.9,\ 0.95,\ 0.98,\ 0.99\) in the discrete binary game. The
rent ratio \(\pi_1/G_{\max}=\Theta_1\sqrt{2D}\) equals
\[0.7130,\quad 0.7554,\quad 0.7809,\quad 0.7894,\]
and \(f_1\) equals
\[0.5046,\quad 0.4866,\quad 0.4777,\quad 0.4751.\]
Linear extrapolation
in \(D\) from the last two points gives \(0.79783\) and \(0.47249\),
against the closed forms \(\sqrt{2/\pi}=0.79788\) and \(0.47261\). The
discrete order at the prior satisfies \(a_H(0)/\sqrt{2D}=0.7994\) at
\(q=0.99\), against the continuous-time value \(2\varphi(0)=0.7979\). The
Gaussian values at \(q=0.99\) are \(0.9852\) and \(0.3453\). At \(q=0.99\) the computed rent ratio \(0.7894\) lies between the ratio
\(\Agg_\Delta/G_{\max}=0.7861\) of the profile of
Theorem~\ref{ng:thm:discrete} and the limit.
The computed binary equilibrium therefore does not approach \(1/3\); its
error approaches \(\phi^*\) of Corollary~\ref{ng:cor:binary}.

\begin{remark}[infinite variance]
For Student-\(t\) with \(1<\mathrm{df}\le2\) the variance is infinite, the
ceiling of Proposition~\ref{ng:prop:universal} is vacuous and the error
functional is undefined, but \(c_1=\E[\xi h(\xi)]\) is finite (it is
finite if and only if \(\mathrm{df}>1\)). The filter and the price of
Theorem~\ref{ng:thm:ct} remain well defined along the path, and the
stated strategy earns the finite rent \(\sigma c_1/\sqrt{2\nu}\); the
verification argument of Theorem~\ref{ng:thm:ct} is given for
\(\Sigma_0<\infty\) and is not extended here. The
normalization by \(G_{\max}\) and the error criterion of Law~III require
\(\Sigma_0<\infty\).
\end{remark}

\section{Heavy tails in the one-shot game}

For a general law the dynamic game with exact pricing has the whole
posterior as its state and we do not solve it. We solve the one-shot game
(\(q\downarrow0\)) for Gaussian (as a test), Laplace, \(t_5\) and \(t_3\),
standardized to unit variance, in three versions: (NE) the nonlinear
equilibrium \(X(v)\) with exact Bayesian price, computed as a fixed point
of the first-order condition of Proposition~\ref{ng:prop:snr} on a grid of
types, with a global deviation check (Laplace and Student-\(t\): \(121\)
types with \(|\xi|\le4\), restandardized, which drops mass
\(6\times10^{-5}\); Gaussian test case: \(181\) types with
\(|\xi|\le6\)); (LBR)
insiders restricted to linear orders \(\beta v\), each choosing the best
\(\beta\) against the exact Bayesian price; (LP) linear pricing, which by
Proposition~\ref{ng:prop:linear} gives \(\pi_n/s=1/(\sqrt n(n+1))\) for
every law.

\begin{table}[!htbp]\centering\small
\begin{tabular}{r|r|rr|rr|rr}
\toprule
 & LP (all laws) & \multicolumn{2}{c|}{Laplace} & \multicolumn{2}{c|}{\(t_5\)} & \multicolumn{2}{c}{\(t_3\)}\\
\(n\) & \(=\) Gauss NE & NE & LBR & NE & LBR & NE & LBR\\
\midrule
\multicolumn{8}{l}{per-insider rent \(\pi_n/s\) (\(\Sigma_0=1\))}\\
1 & 0.5000 & 0.4906 & 0.4782 & 0.4923 & 0.4782 & 0.4654 & 0.4082\\
2 & 0.2357 & 0.2379 & 0.2332 & 0.2384 & 0.2344 & 0.2301 & 0.2132\\
3 & 0.1443 & 0.1487 & 0.1449 & 0.1490 & 0.1457 & 0.1460 & 0.1362\\
4 & 0.1000 & 0.1045 & 0.1010 & 0.1048 & 0.1015 & 0.1039 & 0.0964\\
\midrule
\multicolumn{8}{l}{posterior mean-square error after the auction}\\
1 & 0.5000 & 0.5405 & 0.5573 & 0.5372 & 0.5552 & 0.5855 & 0.5866\\
2 & 0.3333 & 0.3814 & 0.3821 & 0.3788 & 0.3756 & 0.4354 & 0.3925\\
3 & 0.2500 & 0.2958 & 0.2855 & 0.2950 & 0.2796 & 0.3506 & 0.2899\\
4 & 0.2000 & 0.2419 & 0.2260 & 0.2424 & 0.2212 & 0.2948 & 0.2280\\
\bottomrule
\end{tabular}
\caption{One-shot game, exact Bayesian pricing. NE: nonlinear equilibrium; LBR: best linear order against the exact price; LP: linear pricing. First-order residuals below \(10^{-9}\); no profitable deviation found on a grid of own orders for types with \(|\xi|\le3\).}\label{ng:tab:os}
\end{table}

\begin{numresult}[one-shot, Laplace and Student-\(t\)]\label{ng:find:os}
(i) \(\pi_n>\pi_{n+1}>0\) for \(n=1,2,3\) in both NE and LBR for every law
in Table~\ref{ng:tab:os}. (ii) The identity of
Proposition~\ref{ng:prop:snr} holds to \(10^{-9}\) in every case. (iii) Equilibrium orders
are concave in \(|v|\): extreme types shade their orders (the ratio
\(\sqrt n\,X(v)/v\) at \(v=4\) standard deviations is \(0.745,\ 0.738,\ 0.651\) at \(n=1\) for
Laplace, \(t_5\), \(t_3\), against \(1\) for the Gaussian), so the linear
strategy is not an equilibrium outside the Gaussian case. (iv) Against the Gaussian benchmark the sign
of the effect depends on \(n\): the heavy-tailed monopolist earns less
(\(0.4906,\ 0.4923,\ 0.4654\) against \(0.5\)), while for
\(n\ge2\) Laplace and \(t_5\) insiders earn slightly \emph{more} than
Gaussian insiders, and \(t_3\) insiders do for \(n\ge3\). The
one-shot error is larger than the Gaussian \(1/(n+1)\) in every
heavy-tailed case, the opposite of the binary case.
\end{numresult}

\section{Entry}

Theorems~E and~T(E) use only \(\pi_1>\pi_2>\cdots>0\). They therefore
hold verbatim, with the non-Gaussian \(\pi_n\), wherever descent holds:
proved for the binary one-shot game, numerical elsewhere. The
fast-trading statements change as follows.

\begin{proposition}[fast-trading entry limits]\label{ng:prop:entry}
Suppose that, as \(\Delta\downarrow0\), \(\pi_1\to\kappa G_{\max}\),
\(f_1\to\phi^*\), \(\pi_2\to0\) and \(f_n\to0\) for \(n\ge2\), and that
\(\pi_1>\pi_2>\cdots>0\). Put \(z=k/(\kappa G_{\max})\in(0,1)\).
Then under pure or sequential entry the error tends to \(\phi^*\), and in
the mixed equilibrium with \(m\) mixers the entry probability tends to
\(1-z^{1/(m-1)}\) and the error to
\[
 V_m(z)=z^{\frac m{m-1}}+m\,\phi^*\,z\bigl(1-z^{\frac1{m-1}}\bigr),\qquad
 V_\infty(z)=z\,(1-\phi^*\ln z).
\]
The crossover with the pure limit for \(m=2\) is
\(z^*(2)=\sqrt{\phi^*}/\bigl(\sqrt{\phi^*}+\sqrt{1-\phi^*}\bigr)\).
\end{proposition}
\begin{proof}
The proof of the fixed-\(z\) theorem of Chapter~\ref{sec:strategic} uses only the sandwich
\((k-\pi_2)/(\pi_1-\pi_2)\le(1-p_m)^{m-1}\le k/\pi_1\) and the limits of
\(\pi_1,\pi_2,f_1,f_n\). The crossover solves
\((1-2\phi^*)z^2+2\phi^*z=\phi^*\).
\end{proof}

The hypotheses concern exact equilibria of the discrete game and are
not proved for any non-Gaussian law. For the binary law the limits
assumed for \(n=1\) are the continuous-time values of
Corollary~\ref{ng:cor:binary}; that the discrete equilibrium values
converge to them is numerical (the check above), and the proved
counterpart is Theorem~\ref{ng:thm:discrete} for
\(\varepsilon\)-equilibria. The hypothesis \(\pi_2\to0\) is supported by
Numerical result~\ref{ng:find:dyn}(iv) and by the formal rate
\(\Delta^{1/3}\); by \eqref{ng:eq:pif} it follows from \(f_2\to0\), and by
Corollary~\ref{br:cor:window} it follows from hypotheses (B) and (F). It
is not proved unconditionally. With \(\phi^*=0.4726\),
\(z^*(2)=0.4863\) (Gaussian: \(\sqrt2-1=0.4142\)), and \(V_3(z)\ne z\):
the Gaussian coincidence \(V_3(z)=z\) is the equation \(3\cdot\tfrac13=1\).
The non-commutation of the limits \(k\downarrow0\) and
\(\Delta\downarrow0\) is unaffected: it needs only \(\phi^*>0\) and
\(\pi_2\to0\). The scaling \(\hat\Delta(k)=\Theta(k^2)\) of the window
threshold relies on \(\pi_2\asymp\sqrt\Delta\) and does not hold for the
binary law: the formal rate \(\pi_2\asymp\Delta^{1/3}\) gives
\(\hat\Delta(k)=\Theta(k^3)\), and the proved conditional bounds
\(\pi_2=O(\Delta^{1/6})\) (Corollary~\ref{bd:cor:A}) and
\(\pi_2=O(\Delta^{1/10})\) (Corollary~\ref{br:cor:rate}) give only
\(\hat\Delta(k)\ge c\,k^{6}\) and \(\hat\Delta(k)\ge c\,k^{10}\) for
small \(k\), each under its own hypotheses.

\section{Scope and open points}\label{ng:sec:scope}

(a) Existence and uniqueness of the binary dynamic equilibrium are not
proved, for any \(n\) and any \(\Delta>0\); the computed equilibrium is a
symmetric pure-strategy Markov equilibrium found by continuation from the
one-shot solution, verified against one-shot deviations. (b) The dynamic
binary results in Table~\ref{ng:tab:dyn} cover \(n\le4\) and
\(q\le0.99\), that is \(\nu\Delta\ge0.01\) (supplemented for \(n\le3\)
down to \(\Delta=2^{-12}\) by Table~\ref{bl:tab:binary}, and for \(n=2\)
down to \(1-q=10^{-10}\) by Numerical result~\ref{ba:num:branch}). (c) The
rate of the binary duopoly rent: the formal rate is \(\Delta^{1/3}\)
(Formal result~\ref{ba:res:main}); the proved statements are the bound
\eqref{ng:eq:pif}, the conditional bounds \(O(\Delta^{1/10})\) of
Corollary~\ref{br:cor:rate} and \(O(\Delta^{1/6})\) of
Corollary~\ref{bd:cor:A}, and the fourth-order expansion for profiles
with a constant signal size (Theorem~\ref{bd:thm:B}); existence of the
equilibrium, the hypotheses of the two corollaries for an arbitrary
equilibrium, and a proof of the rate \(\Delta^{1/3}\) for equilibria are
open. No logarithmic rate is asserted. (d) For one
insider and every law with finite variance, the continuous-time rent and
error are the limits of exact-pricing \(\varepsilon\)-equilibria of the
discrete game with \(\varepsilon=O(\Delta)\)
(Theorem~\ref{ng:thm:discrete}). For the binary law with one insider,
exact existence is proved at fixed \(\Delta>0\) for a single auction at
every belief and for two auctions with a first-auction position limit,
together with \(\varepsilon\to0\) stability
(Theorems~\ref{be:thm:last} and~\ref{be:thm:two},
Propositions~\ref{be:prop:closed}--\ref{be:prop:strong}); existence for
three or more auctions, the infinite horizon and general non-Gaussian
laws, and convergence of exact equilibria to the equilibrium of
Theorem~\ref{ng:thm:ct} as \(\Delta\downarrow0\), remain open
(Remark~\ref{be:rem:obst}); convergence is checked numerically only for
the binary law. The pricing rule of
Theorem~\ref{ng:thm:ct} is the only one that a smooth Markov equilibrium
with a classical value function can have
(Corollary~\ref{dn:cor:general}); that the equilibrium of
Theorem~\ref{ng:thm:ct} belongs to this class is verified for the Gaussian
law only (Remark~\ref{dn:rem:exist}), and uniqueness outside the class is
open. (e) For Laplace and Student-\(t\) only the
one-shot game and the one-insider results are available; nothing is
established about \(n\ge2\) with frequent trading. (f) The types in the
heavy-tailed one-shot computation are truncated at \(|\xi|\le4\). (g) The
disclosure theorems of Chapter~\ref{sec:strategic} are not revisited.
(h) The bounds of the next section are for symmetric laws; their open
points are listed at its end.

\endgroup

% ===== module md =====
\begingroup
\providecommand{\E}{}\renewcommand{\E}{\mathbb E}
\providecommand{\sign}{}\renewcommand{\sign}{\operatorname{sign}}
\section{Sharp bounds on the monopoly rent factor and the residual error}\label{mod:md}

\noindent
Corollary~\ref{ng:cor:extremal} shows that in the continuous-time
one-insider equilibrium the law \(F\) of the value enters the rent through
the factor \(\kappa(F)\le1\) and the lifetime-weighted error through
\(\phi^*(F)\ge\tfrac13\), and that
\(\tfrac13+\tfrac2{15}(1-\kappa^2)\le\phi^*\le1-\tfrac23\kappa^2\) for every
law. This section asks how far \(\kappa\) and \(\phi^*\) can move at given
values of simple statistics of \(F\). It expresses both functionals
directly in terms of \(F\) (Proposition~\ref{md:prop:functional}) and
bounds them over symmetric laws with finite variance. In terms of
\(\kappa\): \(\tfrac13+\tfrac{22}{105}(1-\kappa^2)\le\phi^*\le1-\tfrac23\kappa^2\),
where the upper bound is a supremum for every \(\kappa\) and the lower
bound is attained exactly when \(\kappa^2\ge3/5\)
(Theorem~\ref{md:thm:kappa}). In terms of the first absolute moment
\(m=\E|v|/\sqrt{\Sigma_0}\): \(\kappa\ge\sqrt{2/\pi}\,m\) and
\(\phi^*\le1-\tfrac{4(\sqrt2-1)}{\pi}m^2\), both sharp, together with a
sharp upper bound on \(\kappa\) (Theorems~\ref{md:thm:km}
and~\ref{md:thm:phim}). In terms of the kurtosis \(K\in[1,3]\): the sharp
upper envelope of \(\kappa\) (Theorem~\ref{md:thm:kurt}). For Student-\(t\)
values with \(\nu_t\downarrow2\) degrees of freedom, \(\kappa^2\) vanishes
linearly in \(\nu_t-2\) while \(1-\phi^*\sim\frac\pi2\sqrt{\nu_t-2}\)
(Theorem~\ref{md:thm:tail}). The extreme point of the class at \(m=1\) is
the two-point law, whose equilibrium and rent are due to
\citet{backbaruch2004}. The exact infimum of \(\phi^*\) for
\(\kappa^2<3/5\) and the exact infimum of \(\kappa\) at given kurtosis
remain open.

\subsection{Setting and the exact functionals}

The value \(v\sim F\) has mean zero and variance \(\Sigma_0\in(0,\infty)\),
and \(\xi\sim N(0,1)\). All statements of this section concern the
equilibrium of Theorem~\ref{ng:thm:ct}, in which
\(\xi\mid\mathcal F^Y_t\sim N(\hat\xi_t,e^{-2\nu t})\) and
\(p_t=\E[v\mid\hat\xi_t]\); uniqueness of that equilibrium is not
addressed, and for the discrete game see Section~\ref{mod:n1}.

\emph{Notation.} In this section, and only here, \(h\) denotes the
standardized quantile map \(h=F^{-1}\circ\Phi/\sqrt{\Sigma_0}\), that is
the \(h\) of the preceding sections divided by \(\sqrt{\Sigma_0}\). It is
nondecreasing with \(\E h(\xi)^2=1\), its Hermite coefficients satisfy
\(c_j^2=w_j\), and \(\kappa=c_1=\E[\xi h(\xi)]\). The letter \(K\) denotes
the kurtosis, \(m\) the standardized first absolute moment, \(\mu\) and
\(\beta\) the two constants defined below, and \(\nu_t\) the degrees of
freedom of a Student-\(t\) law (\(\nu\) remains the announcement rate).

For \(\rho\in[0,1]\) let \((\xi,\xi')\) be standard normal with correlation
\(\rho\) and \(R(\rho)=\E[h(\xi)h(\xi')]\). With
\(\rho_t=1-e^{-2\nu t}=\operatorname{Var}\hat\xi_t\),
Corollary~\ref{ng:cor:extremal} reads
\begin{equation}\label{md:eq:path}
 \frac{\E[(v-p_t)^2]}{\Sigma_0}=1-R(\rho_t),\qquad
 \kappa=\E[\xi h(\xi)],
\end{equation}
\begin{equation}\label{md:eq:phi}
 \phi^*=\nu\int_0^\infty e^{-\nu t}\,\frac{\E[(v-p_t)^2]}{\Sigma_0}\,dt=1-\int_0^1R(1-u^2)\,du .
\end{equation}

\begin{proposition}[functionals of \(F\)]\label{md:prop:functional}
Put \(z_a=\Phi^{-1}(F(a))\), let \(\varphi\) be the normal density (zero at
\(\pm\infty\)) and \(\Phi_2(\cdot,\cdot;\rho)\) the bivariate normal
distribution function with correlation \(\rho\). Then
\[
 \kappa(F)=\frac1{\sqrt{\Sigma_0}}\int_{\mathbb R}\varphi(z_a)\,da,\qquad
 R(\rho)=\frac1{\Sigma_0}\iint_{\mathbb R^2}\bigl[\Phi_2(z_a,z_b;\rho)-F(a)F(b)\bigr]\,da\,db,
\]
and with the Hermite weights \(w_j\) of Corollary~\ref{ng:cor:extremal},
\(\kappa^2=w_1\) and
\begin{equation}\label{md:eq:herm}
 R(\rho)=\sum_{j\ge1}w_j\rho^{\,j},\qquad
 \phi^*=\sum_{j\ge1}w_j(1-a_j),\qquad a_j=\int_0^1(1-u^2)^j\,du=\frac{(2j)!!}{(2j+1)!!}.
\end{equation}
\end{proposition}
\begin{proof}
The two displays are Hoeffding's covariance identity
\(\operatorname{Cov}(X,Y)=\iint[P(X\le x,Y\le y)-P(X\le x)P(Y\le y)]\,dx\,dy\),
applied to the pairs \((\xi,h(\xi))\) and \((h(\xi),h(\xi'))\), together
with the identity of events
\(\{h(\xi)\sqrt{\Sigma_0}\le a\}=\{\xi\le z_a\}\) and
\(\int_{\mathbb R}[\Phi(\min(x,z))-\Phi(x)\Phi(z)]\,dx=\varphi(z)\).
Mehler's formula \citep{mehler1866} gives \(R(\rho)=\sum_jw_j\rho^{\,j}\),
and the formula for \(\phi^*\) follows from \eqref{md:eq:phi}.
\end{proof}

From here on \(F\) is symmetric, so \(h\) is odd and nondecreasing and
\(w_j=0\) for even \(j\). Write \(U=|\xi|\), \(g=|h|\) (a nonnegative
nondecreasing function of \(U\)), and
\[
 m=\E g(U)=\frac{\E|v|}{\sqrt{\Sigma_0}}\in(0,1],\quad K=\frac{\E v^4}{\Sigma_0^2}\in[1,\infty],\quad \mu=\E U=\sqrt{2/\pi},\quad \beta=\frac{4(\sqrt2-1)}{\pi}.
\]

\begin{lemma}[rare jumps]\label{md:lem:rare}
Let \(h_0\in\{\xi,\sign\xi\}\) and \(b\in(0,1)\). For \(M>0\) let
\(s_M=\sign(\xi)\mathbf 1\{|\xi|>M\}\), \(p_M=P(U>M)\), and
\(h_M=b\,h_0+d_Ms_M\) with \(d_M>0\) fixed by \(\E h_M^2=1\). Each
\(h_M\) is odd, nondecreasing and of unit variance, and as
\(M\to\infty\)
\begin{equation}\label{md:eq:rare}
 \phi^*(h_M)\to 1-b^2\bigl(1-\phi^*(h_0)\bigr),\qquad \kappa(h_M)\to b\,\kappa(h_0),\qquad m(h_M)\to b\,m(h_0).
\end{equation}
\end{lemma}
\begin{proof}
\(\E[h_0s_M]=\E[|h_0|;U>M]\) equals \(2\varphi(M)\) or \(p_M\), in both
cases \(o(\sqrt{p_M})\), so \(d_M^2p_M\to1-b^2\) and
\(d_M\,\E[h_0s_M]\to0\). This gives the limits of \(\kappa\) (the
contribution of the jump is \(d_M\E[U;U>M]\to0\)) and of \(m\) (the
contribution is \(d_Mp_M\to0\)). For fixed \(\rho<1\), the cross terms of
\(\E[h_M(\xi)h_M(\xi')]\) are
\(b\,d_M\E[\E[h_0(\xi)\mid\xi']\,s_M(\xi')]\), bounded by
\(b\,d_M\E[U;U>M]\) or \(b\,d_Mp_M\), and the jump term is at most
\(d_M^2p_M\,P(|\xi'|>M\mid|\xi|>M)\to0\). Hence
\(R_M(\rho)\to b^2R_0(\rho)\) on \([0,1)\), with \(0\le R_M\le1\), and
\eqref{md:eq:phi} gives the first limit by dominated convergence.
\end{proof}

A share \(1-b^2\) of the variance placed in very rare, very large values
carries no rent in the limit and is not learned before the announcement.
In numerical examples the approach to the limit is slow, of order \(1/M\).

\subsection{Bounds in the rent factor}

\begin{theorem}[residual error at given rent factor]\label{md:thm:kappa}
For every symmetric \(F\) and every \(t\),
\[
 1-\kappa^2\rho_t-(1-\kappa^2)\rho_t^3\ \le\ \frac{\E[(v-p_t)^2]}{\Sigma_0}\ \le\ 1-\kappa^2\rho_t,
\]
and
\[
 \tfrac13+\tfrac{22}{105}(1-\kappa^2)\ \le\ \phi^*\ \le\ 1-\tfrac23\kappa^2 .
\]
The upper bound is the supremum of \(\phi^*\) at given \(\kappa\), for every
\(\kappa\in(0,1]\); it is attained only at \(\kappa=1\). The lower bound is
attained if and only if \(\kappa^2\ge3/5\). Hence \(\phi^*\ge1/3\), with
equality only for the Gaussian law.
\end{theorem}
\begin{proof}
\(R(\rho)=\kappa^2\rho+\sum_{j\ge3,\,j\text{ odd}}w_j\rho^{\,j}\) with
\(\sum_{j\ge3}w_j=1-\kappa^2\); bound \(0\le\rho^{\,j}\le\rho^3\). In
\eqref{md:eq:herm}, \(1-a_1=1/3\), \(1-a_j\) increases to \(1\), and
\(1-a_3=19/35\). Sharpness above: Lemma~\ref{md:lem:rare} with
\(h_0=\xi\) and \(b\to\kappa\) chosen so that \(\kappa(h_M)=\kappa\); the
value \(1-\tfrac23\kappa^2\) itself would require \(w_j=0\) for
\(1<j<\infty\) and is attained only if \(\kappa=1\). Equality below
requires \(w_1+w_3=1\), that is
\(h=\kappa\,\xi\pm\sqrt{1-\kappa^2}\,\mathrm{He}_3(\xi)/\sqrt6\).
Monotonicity near infinity forces the plus sign, and then \(h'\ge0\)
everywhere is equivalent to \(h'(0)\ge0\), which reads
\(\kappa\ge3\sqrt{1-\kappa^2}/\sqrt6\), that is \(\kappa^2\ge3/5\).
\end{proof}

For \(\kappa^2<3/5\) the lower bound is valid but not sharp; the exact
infimum there is open. For laws that are not symmetric the constant
\(\tfrac{22}{105}\) must be replaced by the \(\tfrac2{15}\) of
Corollary~\ref{ng:cor:extremal}.

\subsection{Bounds in the first absolute moment}

\begin{theorem}[rent factor]\label{md:thm:km}
For \(\tau\in\mathbb R\) let \(g_\tau(U)=(U-\tau)_+\),
\(m(\tau)=\E g_\tau/\sqrt{\E g_\tau^2}\) and
\(\bar\kappa_1(m(\tau))=\E[Ug_\tau]/\sqrt{\E g_\tau^2}\). Then for every
symmetric \(F\)
\[
 \mu\, m\ \le\ \kappa\ \le\ \bar\kappa_1(m) .
\]
The upper bound is attained by \(g=g_\tau/\sqrt{\E g_\tau^2}\). The lower
bound is the infimum of \(\kappa\) at given \(m\); it is attained only at
\(m=1\), by the two-point law. For \(m\ge\mu\) one has
\(\bar\kappa_1(m)=\mu m+\sqrt{(1-\mu^2)(1-m^2)}\).
\end{theorem}
\begin{proof}
Lower: \(\kappa=\E[Ug(U)]\), and \(g\) and \(U\) are both nondecreasing in
\(U\), so \(\E[Ug]\ge\E U\,\E g\) (Chebyshev's association inequality),
with equality only if \(g\) is constant. Sharpness:
Lemma~\ref{md:lem:rare} with \(h_0=\sign\xi\), \(b=m\). Upper: for
\(x\ge0\) the function \(y\mapsto(x-\tau)y-y^2/2\) is maximal on \(y\ge0\)
at \(y=(x-\tau)_+\). Apply this at \(y=c\,g(x)\) with \(c^2=\E g_\tau^2\)
and take expectations: the quadratic terms cancel because \(\E g^2=1\),
and
\(\kappa\le\E[Ug_\tau]/c-\tau\,\E g_\tau/c+\tau m\).
The map \(m(\tau)\) is continuous with limits \(1\) and \(0\) as
\(\tau\to\mp\infty\); choose \(\tau\) with \(m(\tau)=m\). Equality holds
for \(g=g_\tau/c\), which also shows that \(\bar\kappa_1\) is well defined
as a function of \(m\): two values of \(\tau\) with the same \(m(\tau)\)
bound each other's extremal law. For \(\tau\le0\), \(g_\tau=U-\tau\) and
the closed form follows.
\end{proof}

\begin{theorem}[residual error]\label{md:thm:phim}
For every symmetric \(F\) and every \(t\),
\[
 \frac{\E[(v-p_t)^2]}{\Sigma_0}\le1-\frac{2m^2}{\pi}\arcsin\rho_t,\qquad\text{hence}\qquad
 \phi^*\le1-\beta\,m^2 .
\]
The bound on \(\phi^*\) is the supremum at every \(m\in(0,1]\), and it is
attained at \(m=1\) by the two-point law.
\end{theorem}
\begin{proof}
Let \(U'=|\xi'|\). Conditionally on \((U,U')=(x,y)\) the product of signs
has mean \(T(x,y)=\tanh\bigl(\rho xy/(1-\rho^2)\bigr)\), so
\(R(\rho)=\E[g(U)g(U')T(U,U')]\). The density of \((U,U')\) is proportional
to \(e^{-(x^2+y^2)/(2(1-\rho^2))}\cosh\bigl(\rho xy/(1-\rho^2)\bigr)\), whose
logarithm has a nonnegative mixed derivative on \(x,y\ge0\). The pair is
therefore multivariate totally positive of order two, hence associated
\citep{karlinrinott1980,fortuinkasteleynginibre1971}. The functions
\(g(x)g(y)\), \(g(x)\), \(g(y)\) and \(T\) are nondecreasing in each
argument, the last because \(\rho\ge0\). Association gives
\[
 R(\rho)\ge\E[g(U)g(U')]\,\E T(U,U')\ge m^2\,\E T=m^2\,\tfrac2\pi\arcsin\rho .
\]
Integrate with \(\int_0^1\arcsin(1-u^2)\,du=2\sqrt2-2\). Sharpness:
Lemma~\ref{md:lem:rare} with \(h_0=\sign\xi\), \(b=m\).
\end{proof}

\subsection{Bounds in the kurtosis}

\begin{theorem}[upper envelope for \(1\le K\le3\)]\label{md:thm:kurt}
For \(\tau\in\mathbb R\) and \(x>0\) let \(r_\tau(x)\) be the positive root
of \(y^3+\tau y=x\), and put
\[
 K(\tau)=\frac{\E r_\tau(U)^4}{(\E r_\tau(U)^2)^2},\qquad \bar\kappa_4(K(\tau))=\frac{\E[U\,r_\tau(U)]}{\sqrt{\E r_\tau(U)^2}} .
\]
\(K(\tau)\) takes every value in \((1,3)\), with limits \(1\) as
\(\tau\to-\infty\) and \(3\) as \(\tau\to\infty\), and every symmetric
\(F\) with kurtosis at most \(K(\tau)\) has \(\kappa\le\bar\kappa_4(K(\tau))\),
with equality for \(h=r_\tau(|\xi|)\sign(\xi)/\sqrt{\E r_\tau^2}\).
\end{theorem}
\begin{proof}
For \(x>0\) the cubic \(y^3+\tau y-x\) has exactly one positive root, and
on \(y\ge0\) the function \(xy-\tau y^2/2-y^4/4\) is maximal there. Apply
this at \(y=c\,g(x)\) with \(c^2=\E r_\tau^2\) and take expectations. The
quadratic terms cancel because \(\E g^2=1\), and
\(c^4\E g^4\le c^4K(\tau)=\E r_\tau^4\), so the quartic terms leave a
nonpositive remainder and \(c\,\kappa\le\E[Ur_\tau]\). The limits of
\(K(\tau)\) follow from \(r_\tau\approx\sqrt{-\tau}\) and
\(r_\tau\approx x/\tau\); continuity gives all intermediate values. The
extremal \(h\) is odd and nondecreasing, so it is the standardized
quantile map of a symmetric law.
\end{proof}

At \(\tau=0\) the extremal value is a multiple of
\(\sign(\xi)|\xi|^{1/3}\) and the bound is H\"older's: \(K\approx1.2905\),
\(\kappa\le(\E U^{4/3})^{3/4}K^{1/4}\).

\begin{corollary}\label{md:cor:kurt}
For every symmetric \(F\) with finite kurtosis \(K\):
\[
 \kappa\ge\sqrt{\frac{2}{\pi K}},\qquad\phi^*\le1-\frac\beta K;\qquad
 \text{if }K\le3:\quad\phi^*\ge\tfrac13+\tfrac{22}{105}\bigl(1-\bar\kappa_4(K)^2\bigr).
\]
For \(K\ge3\) the kurtosis gives no upper bound on \(\kappa\) below \(1\)
and no lower bound on \(\phi^*\) above \(\tfrac13\): \(\sup\kappa=1\) and
\(\inf\phi^*=1/3\).
\end{corollary}
\begin{proof}
H\"older's inequality gives \(\E v^2\le(\E|v|)^{2/3}(\E v^4)^{1/3}\), that
is \(m\ge K^{-1/2}\); use Theorems~\ref{md:thm:km} and~\ref{md:thm:phim}.
The third inequality combines Theorems~\ref{md:thm:kappa}
and~\ref{md:thm:kurt}. For \(K=3\) take the Gaussian law; for \(K>3\) take
\(h_M=b_M\xi+d_Ms_M\) as in Lemma~\ref{md:lem:rare} with \(b_M\uparrow1\)
chosen so that the kurtosis \(3b_M^4+d_M^4p_M+o(1)\) equals \(K\); then
\(\kappa(h_M)\to1\) and \(\phi^*(h_M)\le1-\tfrac23\kappa(h_M)^2\to\tfrac13\).
\end{proof}

The first two bounds of the corollary are sharp only at \(K=1\). The lower
bound on \(\kappa\) does not have the right order for large \(K\): the
three-point law with \(|v|\in\{0,\sqrt{K\Sigma_0}\}\) has
\(\kappa=2\sqrt K\,\varphi\bigl(\Phi^{-1}(1-1/(2K))\bigr)\sim\sqrt{2\ln K/K}\).
The exact infimum of \(\kappa\) at given \(K\) is open.

\subsection{Tail index}

Kurtosis is infinite for Student-\(t\) with \(\nu_t\le4\), while
Theorems~\ref{md:thm:kappa}--\ref{md:thm:phim} still apply. The behaviour
at the boundary of finite variance is explicit.

\begin{theorem}[Student-\(t\) near infinite variance]\label{md:thm:tail}
Let \(F\) be Student-\(t\) with \(\nu_t=2+\delta\) degrees of freedom (any
scale), \(Q_2(p)=(2p-1)/\sqrt{2p(1-p)}\) the quantile function of
\(t_2\), and \(c_2=\E[\xi\,Q_2(\Phi(\xi))]\approx2.2836\). As
\(\delta\downarrow0\),
\[
 \kappa^2\sim\frac{c_2^2}{2}\,\delta,\qquad 1-\phi^*\sim\frac\pi2\sqrt\delta .
\]
\end{theorem}
\begin{proof}
Let \(q_\delta\) be the unstandardized quantile map, so
\(h=\sqrt{\delta/\nu_t}\,q_\delta\). From
\(P(T>q)=c(\nu_t)q^{-\nu_t}(1+O(q^{-2}))\) and Mills' ratio, uniformly in
\(\nu_t\in[2,3]\),
\begin{equation}\label{md:eq:tail}
 q_\delta(x)=B(\nu_t)\,x^{1/\nu_t}e^{x^2/(2\nu_t)}(1+o(1)),\qquad x\to\infty,
\end{equation}
with \(B\) continuous and positive. Hence \(\xi q_\delta(\xi)\) has an
integrable majorant and \(q_\delta\to q_0\) pointwise, which gives the
first claim.

For the second, \(R(\rho)=\int_0^\infty\mu_\delta(dx)\,r_\delta(x,\rho)\),
where \(\mu_\delta(dx)=2h(x)^2\varphi(x)\,dx\) is a probability measure
and \(r_\delta(x,\rho)=\E[h(\rho x+\varsigma Z)]/h(x)\),
\(\varsigma^2=1-\rho^2\), \(Z\sim N(0,1)\). By \eqref{md:eq:tail} and the
factor \(\delta\), \(\mu_\delta\) gives vanishing mass to bounded sets,
and \(T=\delta x^2/4\) converges in law under \(\mu_\delta\) to
\(\mathrm{Exp}(1)\). Put \(\rho=1-\delta w^2\) and \(x=2\sqrt{T/\delta}\).
Then
\(\rho x+\varsigma Z=x+\bigl(2\sqrt2\,w\sqrt T\,Z-4w^2T\bigr)/x+o(1/x)\),
and \eqref{md:eq:tail} gives
\[
 r_\delta\to\E\exp\bigl(\sqrt2\,w\sqrt T\,Z-2w^2T\bigr)=e^{-w^2T},\qquad R(1-\delta w^2)\to\E e^{-w^2T}=\frac1{1+w^2}.
\]
\emph{Domination.} Put \(u^2=1-\rho\in(0,1]\). For large \(x\),
\eqref{md:eq:tail} and a Gaussian integral
(\(\varsigma^2\le1<\nu_t\)) give
\(\E|h(\rho x+\varsigma Z)|\le C\,h(x)\,e^{-x^2u^2/9}\), because
\(1/\nu_t-\rho^2/(\nu_t-\varsigma^2)=(\nu_t-1)(1-\rho^2)/(\nu_t(\nu_t-\varsigma^2))\ge\tfrac29u^2\)
for \(\nu_t\in[2,3]\). Since \(x^{2/\nu_t}\le x\) for \(x\ge1\), the
large-\(x\) part of \(R(1-u^2)\) is at most
\(C\delta\int x\,e^{-x^2(\delta/(2\nu_t)+u^2/9)}dx\le C'\delta/(\delta+u^2)\),
and the bounded part is \(O(\delta)\). With \(u=\sqrt\delta\,w\),
\[
 1-\phi^*=\sqrt\delta\int_0^{1/\sqrt\delta}R(1-\delta w^2)\,dw\sim\sqrt\delta\int_0^\infty\frac{dw}{1+w^2}=\frac\pi2\sqrt\delta.\qedhere
\]
\end{proof}

Thus \(1-\phi^*\) is of order \(\kappa\), not \(\kappa^2\), along this
family: \(\phi^*\) stays well inside the upper bound of
Theorem~\ref{md:thm:kappa}.

\subsection{Examples}

Exact cases. Gaussian: \(\kappa=1\), \(\phi^*=1/3\). Two-point:
\(\kappa=\mu=\sqrt{2/\pi}\) and \(\phi^*=1-\beta\approx0.47261\); the
equilibrium for this law and its rent are due to \citet{backbaruch2004},
and \(\phi^*\) is the lifetime-weighted error of their equilibrium
(Corollary~\ref{ng:cor:binary}). Uniform: \(\kappa=\sqrt{3/\pi}\),
\(R(\rho)=\frac6\pi\arcsin\frac\rho2\), so
\(\phi^*=1-\frac6\pi\int_0^1\arcsin\frac{1-u^2}2\,du\). The mixture in
Table~\ref{md:tab:laws} is
\(\tfrac12N(\pm\sqrt{\Sigma_0}\,\mu_x,\Sigma_0(1-\mu_x^2))\), with
\(K=3-2\mu_x^4\). The other entries are computed by quadrature.

\begin{table}[!htbp]\centering\small
\begin{tabular}{lrrr|rr|rrr}
\toprule
law & \(K\) & \(m\) & \(\kappa\) & \(\mu m\) & \(\bar\kappa_1(m)\) & lower \(\phi^*(\kappa)\) & \(\phi^*\) & upper \(\phi^*\)\\
\midrule
Gaussian & 3 & .7979 & 1 & .6366 & 1 & .33333 & .33333 & .33333\\
mixture \(\mu_x^2=.5\) & 2.5 & .8249 & .9979 & .6582 & .9989 & .33419 & .33428 & .33607\\
logistic & 4.2 & .7643 & .9959 & .6098 & .9985 & .33504 & .33504 & .33877\\
Student \(t_5\) & 9 & .7351 & .9834 & .5865 & .9946 & .34025 & .34043 & .35535\\
Laplace & 6 & .7071 & .9813 & .5642 & .9888 & .34108 & .34127 & .35798\\
uniform & 1.8 & .8660 & .9772 & .6910 & .9924 & .34278 & .34329 & .36338\\
Student \(t_4\) & \(\infty\) & .7071 & .9671 & .5642 & .9888 & .34688 & .34752 & .37644\\
mixture \(\mu_x^2=.9\) & 1.38 & .9489 & .9405 & .7571 & .9473 & .35754 & .37070 & .41035\\
Student \(t_3\) & \(\infty\) & .6366 & .9098 & .5079 & .9649 & .36942 & .37366 & .44816\\
two-point & 1 & 1 & .7979 & .7979 & .7979 & .40947 & .47261 & .47261\(^\dagger\)\\
\bottomrule
\end{tabular}
\caption{Unit-variance symmetric laws: statistics, rent factor and residual error with the bounds of this section. Upper \(\phi^*\) is the smaller of the bounds of Theorems~\ref{md:thm:kappa} and~\ref{md:thm:phim} (\(\dagger\): from Theorem~\ref{md:thm:phim}).}\label{md:tab:laws}
\end{table}

\subsection{Scope}

The bounds concern the continuous-time one-insider equilibrium of
Theorem~\ref{ng:thm:ct} only; they say nothing about two or more insiders.
For a positive auction interval they apply to the
\(\varepsilon\)-equilibria of Theorem~\ref{n1:thm:main}, whose rent and
error are within \(O(\Delta)\) of \(\kappa G_{\max}\) and \(\phi^*\).
Symmetry is used in every bound;
Proposition~\ref{md:prop:functional} does not need it. Open: the infimum
of \(\phi^*\) for \(\kappa^2<3/5\), the infimum of \(\kappa\) at given
kurtosis, and sharp bounds at joint values of two statistics. The
ingredients (Mehler's formula, Hoeffding's identity, Chebyshev's
inequality, association) are classical, \(R\) is the noise stability of
\(h\) in the sense of Gaussian analysis, and \(\kappa^2\) is the
population form of the Shapiro--Francia statistic for normality. The
two-point constants are not new (\citealp{backbaruch2004}). For
Theorems~\ref{md:thm:kappa}--\ref{md:thm:tail} as statements about this
market a targeted literature search found no earlier source, and to our
knowledge they are new. The search covered versions of the one-insider
model with a non-Gaussian value and the Gaussian correlation identities
behind the proofs (Mehler's formula; see also the theorem of
\citealp{price1958}, on functions of correlated Gaussian inputs). As
inequalities between Hermite weights and moments of a monotone function
they may be known in a literature that the search did not reach, and no
priority is claimed for them in that form.
\par\endgroup

\chapter{Law IV beyond constant capacity}\label{ch:dynamic-capacity}

\begingroup\sloppy
\providecommand{\E}{}\renewcommand{\E}{\mathbb E}
\providecommand{\avg}[1]{}\renewcommand{\avg}[1]{\langle #1\rangle_H}
\providecommand{\Vb}{}\renewcommand{\Vb}{V_\flat}
\noindent
Law IV (Chapter~\ref{sec:cap}) prices trading capacity that is rented at a constant level and a linear
rate. It delivers a competition floor $2k$ for the pricing-error variance, the
cubic law $V_1^3=V_0^2V_\infty$ for the monopoly variance, and a fold at the
maximal sustainable fixed charge $F_c$, beyond which activity collapses
discontinuously. We let capacity $K(t)$ vary in time, with flow rent $kK(t)^p$
($p\ge1$; $p=2$ is the quadratic case, $p=1$ the original law), and add
adjustment or switching costs. Four statements result.
(i) The fold is robust. For every publicly committed capacity schedule, with or
without adjustment costs, the supremal long-run surplus equals the static
$F_c$; the peak $V_1$, the square-root fold and the jump $V_0-V_1$ are
unchanged. The proof is an ergodic Hamilton--Jacobi--Bellman certificate.
(ii) The floor is not robust. Capacity bursts dispose of private information at
vanishing cost, so the minimum solvent average variance becomes
\emph{linear} in the fixed charge and tends to zero with it. Within the
Gaussian linear class, constant capacity with an arbitrary deterministic
time-varying trading intensity restores the static floor, and
adjustment or switching costs put a positive price on every burst.
(iii) The constants $2k$ and the exponent $3$ are artefacts of linear rent. For
rent $kK^p$ the floor splits into a zero-profit and a marginal-cost variance,
the peak obeys $V_1^{2p+1}=2pk\,c(V_1)^{p-1}V_0^{p+1}$, and the Nash variance
tends to zero as the number of insiders grows. A per-insider entry charge $f$
restores the original law exactly, with $2k$ replaced by a free-entry floor
$V_e$ ($=4\sqrt{kf}$ for $p=2$).
(iv) The static threshold does not extend to privately state-contingent
capacity. An explicit linear Gaussian profile covers fixed charges strictly above
$F_c$ and sustains variances strictly below the floor.
\par\medskip

\section{Setting}

\begin{definition}[market]\label{dy:def:market}
The fundamental and the public order flow satisfy
\[
 d\mu_t=-a\mu_t\,dt+dM_t,\qquad dQ_t=x_t\,dt+\sigma_z\,dW_t,\qquad
 x_t=\sum_{i=1}^Nx_{i,t},
\]
with $a>0$, $\sigma_z>0$, $M$ a square-integrable martingale with predictable
bracket $\Sigma t$, $\Sigma>0$, and $W$ a Brownian motion independent of $(\mu_0,M)$. With
$\mathcal Q_t$ the augmented filtration of $Q$,
\[
 p_t=\E[\mu_t\mid\mathcal Q_t],\quad e_t=\mu_t-p_t,\quad
 c_t=\E[x_te_t\mid\mathcal Q_t].
\]
Rates are progressive and locally square integrable, and the innovations
representation of $p$ holds. Put
\[
 A(V)=\Sigma-2aV,\qquad c(V)=\sigma_z\sqrt{A(V)},\qquad V_0=\frac{\Sigma}{2a}.
\]
The \emph{Gaussian linear class} consists of the Gaussian market with informed
observation of $\mu$ and rates $x_{i,t}=\beta_i(t)e_t$ with deterministic
slopes; there $v_t=\E[e_t^2]$ is the posterior variance and solves
$\dot v=A(v)-\beta^2v^2/\sigma_z^2$, $\beta=\sum_i\beta_i$.
\end{definition}

\begin{definition}[capacity technology]\label{dy:def:tech}
Insider $i$ holds capacity $K_i(t)\ge0$, pays execution cost
$x_{i,t}^2/(2K_i(t))$ and flow rent $\mathsf r(K_i(t))=kK_i(t)^p$ with $k>0$,
$p\ge1$. (Zero capacity forces a zero rate.) Three classes of schedules are
distinguished.
\begin{itemize}
\item[$\mathcal K_c$] \emph{Constant}: $K_i(t)\equiv K_i$. With $p=1$ this is
Law IV, where capacity is written $T_i$.
\item[$\mathcal K_d$] \emph{Deterministic}: $K_i$ is a nonnegative measurable
function of time, in particular piecewise constant. Such a schedule is committed
ex ante or, equivalently in the Gaussian linear class, is a feedback on the
public state $v_t$.
\item[$\mathcal K_s$] \emph{State contingent}: $K_i(t)$ is adapted to the
insider's own information.
\end{itemize}
An \emph{adjustment cost} is a functional $\Gamma_H(K)\ge0$ on schedules over
$[0,H]$ that vanishes on constant schedules; examples are
$\frac{\gamma}{2}\int_0^H\dot K^2\,dt$ and $S$ times the number of switches of
a piecewise-constant schedule. Averages are
$\avg Z=H^{-1}\E\int_0^HZ_t\,dt$,
\[
 V_H=\avg{e^2},\qquad
 \Pi_H=\avg{xe}-\sum_i\Bigl\langle\frac{x_i^2}{2K_i}+kK_i^p\Bigr\rangle_H
 -\frac{\Gamma_H}{H},
\]
and $V,\Pi$ denote limits when they exist. A profile is solvent at aggregate
fixed charge $F$ if $\Pi\ge F$. Throughout, $v_0=\E[e_0^2]\le V_0$, so that
$v_t\le V_0$ for all $t$.
\end{definition}

The exponents and the constant
\[
 \omega=\frac{p}{p+1},\qquad\theta=2\omega=\frac{2p}{p+1}\in[1,2),\qquad
 \chi=\frac{(p+1)\,k^{1/(p+1)}}{(2p)^{\omega}}
\]
recur. For $p=1$: $\omega=\frac12$, $\theta=1$, $\chi=\sqrt{2k}$. For $p=2$:
$\omega=\frac23$, $\theta=\frac43$, $\chi=3k^{1/3}/2^{4/3}$, $\chi^3=27k/16$.
Note $\chi^{p+1}\theta^{p+1}=2pk$.

\section{The static law under convex rent}

\begin{lemma}[reduced cost]\label{dy:lem:cost}
For $s\ge0$,
$\inf_{K>0}\{s/K+kK^p\}=(p+1)p^{-\omega}k^{1/(p+1)}s^{\omega}$, attained at
$K^{p+1}=s/(pk)$ when $s>0$. Hence delivering covariance $m=\E[xe]$ at variance
$v=\E[e^2]$ with a deterministic capacity costs at least
\[
 \inf_{K>0}\Bigl\{\frac{m^2}{2Kv}+kK^p\Bigr\}=\chi\,|m|^{\theta}v^{-\omega},
 \qquad\text{so}\qquad
 \text{surplus}\le\pi(v,m):=m-\chi\,|m|^{\theta}v^{-\omega}.
\]
For $N$ insiders with separate capacities and $\sum_im_i=m$,
$\sum_i\chi|m_i|^\theta v^{-\omega}\ge N^{1-\theta}\chi|m|^\theta v^{-\omega}$,
which is the single-insider cost at rent coefficient $k_N=kN^{1-p}$.
\end{lemma}

\begin{proof}
The first-order condition is $s/K^2=pkK^{p-1}$, and at the minimizer the value
is $(p+1)kK^p$. Cauchy--Schwarz gives $\E[x^2]\ge m^2/v$; put $s=m^2/(2v)$.
The last claim is Jensen's inequality for $t\mapsto|t|^\theta$, and
$N^{1-\theta}=(N^{1-p})^{1/(p+1)}$.
\end{proof}

\begin{theorem}[static envelope, two floors, peak law, fold]\label{dy:thm:static}
Let $p\ge1$, and $\Sigma>4ak$ if $p=1$. A stationary single-insider profile
($N=1$) of the Gaussian linear class with constant capacity and variance
$V\in(0,V_0)$ earns at most
\[
 \Phi_p(V)=c(V)\bigl(1-u(V)\bigr),\qquad
 u(V)=\chi\,c(V)^{\theta-1}V^{-\omega},
\]
with equality at $\beta=c(V)/V$ and
$K^*(V)=\bigl(c(V)^2/(2pkV)\bigr)^{1/(p+1)}$. With $N$ insiders the same
bound holds with $k$ replaced by $k_N=kN^{1-p}$ (Lemma~\ref{dy:lem:cost});
for $p>1$ and $N\ge2$ this envelope is strictly larger than $\Phi_p$, so
statements (a) to (d) below are then read at $k_N$. The cost share $u$ is
strictly decreasing. Moreover:
\begin{enumerate}
\item[(a)] \emph{Zero-profit floor.} $\Phi_p(V)>0$ if and only if $V>\Vb$,
where $\Vb$ is the unique root of
$V^p=(p+1)^{p+1}(2p)^{-p}\,k\,c(V)^{p-1}$.
\item[(b)] \emph{Marginal floor.} $\partial_m\pi(V,c(V))>0$ if and only if
$V>V_m$, where $V_m$ is the unique root of $V^p=2pk\,c(V)^{p-1}$. One has
$\Vb\le V_m$, with equality precisely when $p=1$, where both equal $2k$.
\item[(c)] \emph{Peak.}
\[
 \Phi_p'(V)=\frac{c(V)\,[\theta u(V)V_0-V]}{2V(V_0-V)} .
\]
$\Phi_p$ has a unique maximizer $V_1\in(V_m,V_0)$, characterized by
$u(V_1)=V_1/(\theta V_0)$, equivalently
\[
 V_1^{\,2p+1}=2pk\;c(V_1)^{\,p-1}\;V_0^{\,p+1},
 \qquad K^*(V_1)=\frac{c(V_1)V_0}{V_1^2}.
\]
\item[(d)] \emph{Threshold and fold.}
$F_c:=\Phi_p(V_1)=\sigma_z\sqrt\Sigma\,(1-V_1/V_0)^{1/2}
\bigl(1-V_1/(\theta V_0)\bigr)$ and
\[
 \Phi_p''(V_1)=-\frac{c(V_1)}{2V_1(V_0-V_1)}
 \Bigl[1+\omega+\frac{(\theta-1)V_1}{2(V_0-V_1)}\Bigr]<0 .
\]
For $0<F<F_c$ the stationary solvent variances form $[V_-(F),V_+(F)]$ with
$V_\pm(F)=V_1\pm\sqrt{2(F_c-F)/(-\Phi_p''(V_1))}+O(F_c-F)$; at $F_c$ only $V_1$
remains; for $F>F_c$ none. The minimum solvent variance jumps by $V_0-V_1$.
\end{enumerate}
For $p=1$ these are the statements of Law IV: $\Vb=V_m=V_\infty=2k$,
$V_1^3=V_0^2V_\infty$, $F_c=\sigma_z\sqrt\Sigma(1-V_1/V_0)^{3/2}$. For $p=2$:
$\Vb^2=\frac{27}{16}k\,c(\Vb)$, $V_m^2=4k\,c(V_m)$ and
$V_1^5=4k\,c(V_1)\,V_0^3$.
\end{theorem}

\begin{proof}
Stationarity gives $m=\beta V=c(V)$ from the filtering equation, and
Lemma~\ref{dy:lem:cost} (whose Cauchy--Schwarz step is an equality for $x=\beta e$)
gives the envelope and the optimal capacity. Since $c$ and $V^{-\omega}$
decrease, so does $u$; $u(0+)=\infty$, and $u(V_0-)=0$ for $p>1$ while
$u(V_0)=\sqrt{2k/V_0}<1$ for $p=1$. Thus $u=1$ and $\theta u=1$ have unique
roots; raising to the power $p+1$ and using $\chi^{p+1}=(p+1)^{p+1}(2p)^{-p}k$,
$\chi^{p+1}\theta^{p+1}=2pk$ gives (a) and (b), and
$\partial_m\pi(V,c(V))=1-\theta u(V)$. For (c), $c'=-c/(2(V_0-V))$ and
$u'/u=-(\theta-1)/(2(V_0-V))-\omega/V$, so
\[
 \Phi_p'=c'(1-\theta u)+\frac{\omega uc}{V}
 =\frac{c}{2V(V_0-V)}\bigl[-V(1-\theta u)+2\omega u(V_0-V)\bigr]
\]
and $2\omega=\theta$ collapses the bracket to $\theta uV_0-V$, which is strictly
decreasing, positive at $V_m$ (where $\theta u=1$) and negative near $V_0$.
Raising $\theta u(V_1)V_0=V_1$ to the power $p+1$ gives the peak law. The
capacity follows from $K^{*\,p+1}=c^2/(2pkV)$ and the peak law.
Differentiating the bracket at its zero gives $\Phi_p''(V_1)$; the remaining
claims follow from strict unimodality and Taylor's theorem.
\end{proof}

\begin{remark}[what the cubic law is]\label{dy:rem:cubic}
Write $M(V)=2pk\,c(V)^{p-1}$. Then $V_m^p=M(V_m)$ and
$V_1^{2p+1}=V_0^{p+1}M(V_1)$. For $p=1$ the function $M$ is the constant $2k$,
which is why a single number is at once the zero-profit variance, the
marginal-cost variance, the competitive limit and the factor in the cubic.
Constant returns of the reduced cost ($\theta=1$) is the only source of the
coincidence. For $p>1$ the floor depends on noise and fundamentals through
$c$, exists for every $k$, and the exponent pair $(2,1)/3$ becomes
$(p+1,p)/(2p+1)$ up to the factor $c(V_1)^{p-1}$.
\end{remark}

\begin{theorem}[competition under convex rent]\label{dy:thm:nash}
Adopt the linear game of Law IV: insiders commit constant capacities and
stationary slopes $x_i=b_ie$, each maximizing average profit against rivals'
slopes and the price rule $dp=-ap\,dt+\lambda\,dQ$, with competitive pricing on
the equilibrium path. Let $p\ge1$, with $\Sigma>4ak$ if $p=1$. Let $q(V)=A(V)/V$ and
$u_N(V)=\chi\,(c(V)/N)^{\theta-1}V^{-\omega}$. For every $N\ge1$ the stable
linear equilibrium is unique and symmetric. Its variance $V_N$ is the unique
root of
\[
 \theta\,u_N(V)\,\bigl[Na+(N-\tfrac12)q(V)\bigr]=Na+(N-1)q(V),
\]
with $b_i=c(V_N)/(NV_N)$ and profit $\pi_N=(c(V_N)/N)(1-u_N(V_N))$ per insider.
$V_1$ is the monopoly peak of Theorem~\ref{dy:thm:static}. As $N\to\infty$,
\[
 V_N^{\,p}\sim 2pk\Bigl(\frac{\sigma_z\sqrt\Sigma}{N}\Bigr)^{p-1},
 \qquad N\pi_N\to\frac{p-1}{2p}\,\sigma_z\sqrt\Sigma .
\]
Thus $V_N\downarrow2k$ and $N\pi_N\to0$ when $p=1$, whereas for $p>1$ the
competitive variance tends to zero and aggregate rents do not vanish.
\end{theorem}

\begin{proof}
Let $d_i=a+\lambda\sum_{j\ne i}b_j$ and $D=\Sigma+\lambda^2\sigma_z^2$. A
deviation to slope $z\ge0$ gives variance $U=D/(2(d_i+\lambda z))$, and by
Lemma~\ref{dy:lem:cost} (with $m=zU$, $v=U$) optimized profit
$zU-\chi z^\theta U^{\omega}$. Using $U'=-\lambda U/(d_i+\lambda z)$ its
derivative is
\[
 \frac{U}{d_i+\lambda z}\Bigl[d_i-\theta\,\hat u(z)\,(d_i+\lambda z/2)\Bigr],
 \qquad \hat u(z)=\chi z^{\theta-1}U^{\omega-1}.
\]
$\hat u$ is strictly increasing in $z$ because $\theta\ge1$, $U$ decreases
strictly and $\omega<1$, so the
bracket decreases strictly and an interior zero is the unique maximum. In
equilibrium $\lambda\sum_ib_i=q(V)$ and $d_i=a+q-\lambda b_i$, so each $b_i$
solves $G(b):=(a+q)(\theta\hat u-1)+\lambda b(1-\theta\hat u/2)=0$. A root needs
$\theta\hat u<1$; on $\{\theta\hat u<2\}$, an interval containing $0$,
$G'=\theta\hat u'(a+q-\lambda b/2)+\lambda(1-\theta\hat u/2)>0$ since
$\lambda b\le q$. Hence the root is unique and all slopes coincide:
$\lambda b=q/N$, $d=a+(N-1)q/N$, $\hat u=u_N(V)$, which is the displayed
equation. Its left side over $Na+(N-\frac12)q$ is decreasing in $V$ from
$+\infty$; the ratio $(Na+(N-1)q)/(Na+(N-\frac12)q)$ increases in $V$ to $1$
at $V_0$, where $\theta u_N<1$. This gives existence and uniqueness. At $N=1$
the equation reads $\theta u=a/(a+q/2)=V/V_0$. As $N\to\infty$ the ratio tends
to $1$, so $\theta u_N(V_N)\to1$; for $p>1$ this forces $V_N\to0$,
$c(V_N)\to\sigma_z\sqrt\Sigma$ and
$V_N^p\sim\theta^{p+1}\chi^{p+1}(c/N)^{p-1}$, and
$N\pi_N\to\sigma_z\sqrt\Sigma(1-1/\theta)$.
\end{proof}

\begin{proposition}[free entry restores Law IV]\label{dy:prop:entry}
Let $p>1$ and let each active insider pay a fixed charge $f>0$. By
Lemma~\ref{dy:lem:cost}, $N$ insiders have envelope $\Phi_{p,N}$, namely $\Phi_p$
with $k$ replaced by $kN^{1-p}$. Treating $N>0$ as continuous,
\[
 \sup_{N>0}\bigl\{\Phi_{p,N}(V)-Nf\bigr\}
 =c(V)\Bigl(1-\sqrt{V_e/V}\Bigr),\qquad
 V_e^{\,p}=2pk\Bigl(\frac{2pf}{p-1}\Bigr)^{p-1},
\]
attained at per-insider scale $c(V)/N=\frac{2pf}{p-1}\sqrt{V/V_e}$. For
$p=2$, $V_e=4\sqrt{kf}$. Consequently, when $V_e<V_0$, the variances at
which some number of insiders (a continuum count) is solvent are
exactly $[V_e,V_0)$, the net envelope is the Law IV
envelope with $2k$ replaced by $V_e$, its peak satisfies the cubic law
$V_1^3=V_0^2V_e$, and its maximum is
$\sigma_z\sqrt\Sigma(1-V_1/V_0)^{3/2}$ (while for $V_e\ge V_0$ no active
continuum count is solvent).
For integer $N$ the left side is no larger, with equality when the optimal $N$
is an integer. In the Nash equilibrium of Theorem~\ref{dy:thm:nash} with entry at
indifference, $\pi_N=f$, one has $V_N=V_e(1+o(1))$ as $f\downarrow0$ along
the values $f=\pi_N$.
\end{proposition}

\begin{proof}
Per insider, with $m=c(V)/N$, average cost is
$\alpha(m)=\chi m^{\theta-1}V^{-\omega}+f/m$ and total net surplus is
$c(V)(1-\alpha(m))$. The minimizer satisfies
$(\theta-1)\chi m^\theta V^{-\omega}=f$, so
$\alpha_{\min}=\theta f/((\theta-1)m_e)$ with
$m_e=(fV^\omega/((\theta-1)\chi))^{1/\theta}\propto V^{1/2}$ because
$\omega/\theta=\frac12$. Hence $\alpha_{\min}=\sqrt{V_e/V}$, where $V_e$ is
defined by $\alpha_{\min}=1$, i.e.\ $m_e=\theta f/(\theta-1)=2pf/(p-1)$ and
$V_e^\omega=\chi\theta^\theta(\theta-1)^{1-\theta}f^{\theta-1}$; raising to the
power $p+1$ gives the formula. The remaining claims are Law IV applied to the
resulting envelope. For the Nash statement, Theorem~\ref{dy:thm:nash} gives
$c/N\to2pf/(p-1)$ and $V_N^p\sim2pk(c/N)^{p-1}$.
\end{proof}

\section{Dynamic deterministic schedules}

From now on $k$ stands for $k_N=kN^{1-p}$ when $N$ insiders are present
(Lemma~\ref{dy:lem:cost}); $\Phi=\Phi_p$, and $V_m,V_1,F_c$ are those of
Theorem~\ref{dy:thm:static}.

\begin{lemma}[flow reduction]\label{dy:lem:flow}
Let the schedules lie in $\mathcal K_d$. Put $v_t=\E[e_t^2]$,
$y_t=\E[c_t^2]/\sigma_z^2$ and let $\varpi_t$ be the expected surplus flow
before adjustment costs. Then $v$ is absolutely continuous and, for almost
every $t$,
\[
 \dot v_t=A(v_t)-y_t,\qquad
 \varpi_t\le h_{v_t}(y_t),\qquad
 h_v(y):=\max_{0\le m\le\sigma_z\sqrt y}\pi(v,m)\quad(h_0:=0).
\]
For each $v>0$, $h_v$ is concave and nondecreasing in $y$. With
$m^*(v)=\arg\max_{m\ge0}\pi(v,m)\in[0,\infty]$,
$h_v(y)=\pi(v,\min\{\sigma_z\sqrt y,m^*(v)\})$. In the Gaussian linear class
the first relation holds with $y=\beta^2v^2/\sigma_z^2$ and
$\varpi\le\pi(v,\sigma_z\sqrt y)$, with equality for $N=1$ at the
capacity of Lemma~\ref{dy:lem:cost}.
\end{lemma}

\begin{proof}
The innovations representation gives
$dp=-ap\,dt+(c_t/\sigma_z)\,dI_t$. Subtracting the second-moment equation of
$p$ from that of $\mu$ and using $\E[e_tp_t]=0$ gives
$v_t=v_0+\int_0^t(A(v_s)-y_s)\,ds$. Let $m_t=\E[x_te_t]=\E[c_t]$; then
$m_t\le\sigma_z\sqrt{y_t}$. Since $K_i(t)$ is deterministic, Cauchy--Schwarz
at fixed $t$ and Lemma~\ref{dy:lem:cost} give $\varpi_t\le\pi(v_t,m_t)$ if
$m_t\ge0$ and $\varpi_t\le m_t<0\le h$ otherwise. If $v_t=0$ then $m_t=0$.
The map $m\mapsto\pi(v,m)$ is concave on $[0,\infty)$ because $\theta\ge1$,
hence nondecreasing on $[0,m^*(v)]$; composing with the concave
$y\mapsto\sigma_z\sqrt y$ and truncating at $m^*$ gives the formula and
concavity.
\end{proof}

The truncation at $m^*$ has a meaning: information released beyond the
revenue-maximizing rate is released without revenue. Define the \emph{relaxed
stationary value}
\[
 \mathcal H(V)=h_V(A(V))=\max_{0\le m\le c(V)}\pi(V,m)=
 \begin{cases}\Phi(V),&V_m\le V<V_0,\\
 \max_{m\ge0}\pi(V,m),&0<V<V_m.\end{cases}
\]
For $p=1$, $\mathcal H=\Phi^+$. For $p=2$ the lower branch is
$\mathcal H(V)=V^2/(16k)$, attained at $m^*=V^2/(4k)$ with
$K=\beta=V/(4k)$. In general the lower branch is increasing in $V$, so
\begin{equation}\label{dy:eq:maxH}
 \max_{0<V<V_0}\mathcal H(V)=\Phi(V_1)=F_c .
\end{equation}

\begin{theorem}[ergodic HJB certificate; the threshold survives]
\label{dy:thm:hjb}
For every profile with schedules in $\mathcal K_d$, Gaussian or not, and every
horizon $H>0$,
\[
 \Pi_H\le F_c+\frac{\sigma_z^2V_0}{2F_cH},
 \qquad\text{hence}\qquad\limsup_{H\to\infty}\Pi_H\le F_c .
\]
The bound is attained by the constant schedule $K\equiv K^*(V_1)$ with
$\beta\equiv c(V_1)/V_1$. Time-varying committed capacity therefore neither
raises the maximal sustainable fixed charge nor moves the peak variance.
\end{theorem}

\begin{proof}
Let $q(v)=\partial_m\pi(v,c(v))\,\sigma_z^2/(2c(v))$ for $V_m<v<V_0$ and
$q(v)=0$ for $0\le v\le V_m$. This is a supergradient of the concave function
$h_v$ at $y=A(v)$, it is continuous and nonnegative, and
$q(v)\le\sigma_z/(2\sqrt{A(v)})$. Concavity gives the stationary
Hamilton--Jacobi--Bellman identity
\[
 \sup_{y\ge0}\bigl\{h_v(y)+q(v)\,(A(v)-y)\bigr\}=\mathcal H(v),\qquad0<v<V_0 .
\]
Let $q_n=\min\{q,n\}$ on $[0,V_0)$ and $q_n(V_0)=n$. Where $q(v)>n$ one has
$A(v)<\sigma_z^2/(4n^2)$ and $h_v(y)-ny\le\sigma_z\sqrt y-ny\le
\sigma_z^2/(4n)$, so for all $v\in[0,V_0]$ and $y\ge0$
\[
 h_v(y)+q_n(v)\,(A(v)-y)\le\max\{\mathcal H(v),\,\sigma_z^2/(2n)\}.
\]
Take $n=\sigma_z^2/(2F_c)$ and $G_n(v)=\int_0^vq_n$, a $C^1$ function with
$0\le G_n\le nV_0$. By Lemma~\ref{dy:lem:flow} and \eqref{dy:eq:maxH},
$\varpi_t\le F_c-\frac{d}{dt}G_n(v_t)$ for almost every $t$. Integrate over
$[0,H]$ and discard $\Gamma_H\ge0$.
\end{proof}

\begin{lemma}[free disposal by capacity bursts]\label{dy:lem:burst}
In the Gaussian linear class let $0<v'<v\le V_0$ and $\varepsilon>0$. For all
sufficiently small $\tau>0$ there are constants $\beta,K$ on $[0,\tau]$ that
carry the variance from $v$ to $v'$ with nonnegative revenue and total cost
below $\varepsilon$.
\end{lemma}

\begin{proof}
For constant $\beta$ the Riccati flow is monotone and continuous in $\beta$,
and reaches $v'$ at time $\tau$ for a unique $\beta$. Along it
$\beta^2v_t=\sigma_z^2y_t/v_t\le\sigma_z^2y_t/v'$ and
$\int_0^\tau y\,dt=v-v'+\int_0^\tau A\,dt\le v-v'+\Sigma\tau$. The cost is
therefore at most
$\sigma_z^2(v-v'+\Sigma\tau)/(2Kv')+kK^p\tau$, which tends to zero for
$K=\tau^{-1/(2p)}$.
\end{proof}

\begin{theorem}[dynamic frontier; the floor fails]\label{dy:thm:frontier}
Let
\[
 \ell_t=\max_{0<V<V_0}\frac{\mathcal H(V)}{V}=\frac{\Phi(V_t)}{V_t},
 \qquad F_t=\Phi(V_t),
\]
where $V_t\in(V_m,V_1)$ is the unique solution of $V\Phi'(V)=\Phi(V)$, i.e.\ of
$u(V)=(2-r)/(2(1+\omega-r))$ with $r=V/V_0$.
\begin{enumerate}
\item[(a)] Every profile with schedules in $\mathcal K_d$ and limits $(V,\Pi)$
satisfies $\Pi\le\ell_tV$. If $\Phi$ is concave on $[V_t,V_1]$, in particular
if $V_1\le(1+\omega)V_0/2$, then also $\Pi\le\Phi(V)$ for $V_t\le V\le V_1$.
\item[(b)] For every $\bar V\in(0,V_t]$ and $\varepsilon>0$ there is a periodic
profile of the Gaussian linear class with piecewise-constant slope and capacity
such that $|V-\bar V|<\varepsilon$ and $\Pi>\ell_t\bar V-\varepsilon$.
\item[(c)] Consequently the minimum solvent average variance under dynamic
committed capacity is the infimum
\[
 v^*_{\rm dyn}(F)=\frac{F}{\ell_t}\qquad(0<F\le F_t),
\]
which is linear in $F$, strictly below the static $V_-(F)$ for $F<F_t$, and
tends to $0$ as $F\downarrow0$, whereas $V_-(F)\downarrow\Vb>0$. Under the
concavity hypothesis $v^*_{\rm dyn}(F)=V_-(F)$ for $F_t\le F\le F_c$.
\end{enumerate}
For $p=1$ and $a\downarrow0$: $V_t=9k/2$, $F_t=F_c/3$ and
$v^*_{\rm dyn}(F)=\frac{27k}{2}\,F/F_c$, against the static
$2k/(1-F/F_c)^2\ge2k$.
\end{theorem}

\begin{proof}
\emph{Tangency.} $\mathcal H(V)/V$ vanishes at both ends and is increasing on
$(0,V_m]$. At $V_m$, where $\theta u=1$,
$\Phi'=\omega uc/V=c/(2V)>c(1-1/\theta)/V=\Phi/V$ since $\theta<2$. So the
maximum lies in $(V_m,V_0)$, where stationarity of $\Phi/V$ reads
$-\frac{V}{2(V_0-V)}(1-\theta u)+\omega u=1-u$, which rearranges to the stated
equation. Its right side increases in $r$ while $u$ decreases, so the root is
unique; at $V_1$, $u=r/\theta$ is below the right side because
$(1-r)(\theta-r)>0$, whence $V_t<V_1$.

\emph{(a).} Let $L(v)=d+\ell v$ with $\ell\ge0$, $d\ge0$ dominate $\mathcal H$
on $(0,V_0)$. With $q_n,G_n$ as in the proof of Theorem~\ref{dy:thm:hjb},
\[
 \varpi_t-\ell v_t\le\max\{\mathcal H(v_t),\sigma_z^2/(2n)\}-\ell v_t
 -\tfrac{d}{dt}G_n(v_t)\le d+\frac{\sigma_z^2}{2n}-\tfrac{d}{dt}G_n(v_t).
\]
Averaging, $\Pi_H-\ell V_H\le d+\sigma_z^2/(2n)+nV_0/H$; let $H\to\infty$ and
then $n\to\infty$. The line $\ell_tv$ dominates by definition. If $\Phi$ is
concave on $[V_t,V_1]$, its tangent at $V$ in that interval has slope in
$[0,\ell_t]$, lies above $\Phi(V_t)-\ell_t(V_t-v)=\ell_tv\ge\mathcal H(v)$ for
$v<V_t$, above $\Phi$ on $[V_t,V_1]$ and above $F_c$ to the right of $V_1$; its
intercept is nonnegative. The sufficient condition follows from
$c''<0$ and $\frac{d^2}{dV^2}(\Sigma/V-2a)^\omega\ge0$ for
$V\le(1+\omega)V_0/2$.

\emph{(b).} Fix $w=\bar V/V_t$ and small $\epsilon,\delta>0$. Hold $V_t$ with
the static optimum for a time $T_1$, earning $\Phi(V_t)T_1$. Dump to $\epsilon$
by Lemma~\ref{dy:lem:burst}. For a time $T_2=T_1(1-w)/w$ alternate free growth
from $\epsilon$ to $2\epsilon$ (zero slope, zero capacity) with dumps back to
$\epsilon$; there are at most $1+\Sigma T_2/\epsilon$ dumps, and
Lemma~\ref{dy:lem:burst} makes their total cost less than $\delta$. Finally grow
freely from $\epsilon$ to $V_t$, which takes a time $T_3$ bounded independently
of $T_1$. Over the cycle the mean variance lies between
$V_tT_1/(T_1+T_2+T_3)$ and $(V_t(T_1+T_3)+2\epsilon T_2)/(T_1+T_2+T_3)$ up to
burst durations, and the mean profit is at least
$(\Phi(V_t)T_1-2\delta)/(T_1+T_2+T_3)$. Let $T_1\to\infty$ and
$\epsilon,\delta\to0$.

\emph{(c)} combines (a) and (b); strictness holds because $\ell_tV>\Phi(V)$ for
$V<V_t$.
\end{proof}

\begin{theorem}[constant capacity restores the static envelope]
\label{dy:thm:const}
In the Gaussian linear class let the capacities be constant, with arbitrary
measurable deterministic slopes. If the limits exist and $0<V<V_0$, then
$\Pi\le\Phi(V)$. In particular solvency at any $F\ge0$ requires $V\ge\Vb$:
variation of trading intensity alone cannot breach the floor.
\end{theorem}

\begin{proof}
By Cauchy--Schwarz across insiders and convexity of $\mathsf r$ it suffices to treat
one insider with capacity $K$ and rent constant $\mathsf r$. The flow is
$f(v,y)=\sigma_z\sqrt y-\sigma_z^2y/(2Kv)-\mathsf r$, concave in $y$, and
\[
 \Psi_K(v):=f(v,A(v))=c(v)-\frac{\sigma_z^2}{2K}\Bigl(\frac\Sigma v-2a\Bigr)
 -\mathsf r
\]
is concave on $(0,V_0]$ with $\Psi_K\le\Phi$. Let $L$ be a supporting line of
$\Psi_K$ at $V$, with slope $\ell$. With
$q(v)=\partial_yf(v,A(v))=\sigma_z/(2\sqrt{A(v)})-\sigma_z^2/(2Kv)$, concavity
in $y$ gives $f(v,y)+q(v)(A(v)-y)\le\Psi_K(v)\le L(v)$. Truncate
$q_n=\max\{-n,\min\{q,n\}\}$. Where $q>n$, $A<\sigma_z^2/(4n^2)$ and the left
side with $q_n$ is at most $\sigma_z^2/(2n)-\mathsf r\le
\Psi_K(v)+\sigma_z^2/(2n)+\sigma_z^2A(v)/(2Kv)$, and
$\sigma_z^2A(v)/(2Kv)<\sigma_z\sqrt{A(v)}/2<\sigma_z^2/(4n)$ there, because
$q>n$ gives $\sigma_z^2/(2Kv)<\sigma_z/(2\sqrt{A(v)})$. Where $q<-n$, one has
$v<\sigma_z^2/(2Kn)$ and, with $B=\sigma_z^2/(2Kv)-n>\sigma_z/(2\sqrt{A})$, the
left side is at most $\sigma_z^2/(4B)-nA(v)-\mathsf r\le
\sigma_z\sqrt\Sigma/2-nA(v)$, which lies below $\min_{[0,V_0]}L$ for large $n$.
Hence $f(v,y)+q_n(v)(A(v)-y)\le L(v)+\varepsilon_n$ with $\varepsilon_n\to0$,
uniformly on $(0,V_0]$. Since $G_n=\int q_n$ is $C^1$ and bounded on $[0,V_0]$,
averaging $\varpi_t-\ell v_t\le L(0)+\varepsilon_n-\frac{d}{dt}G_n(v_t)$ gives
$\Pi-\ell V\le L(0)$, that is, $\Pi\le\Psi_K(V)$.
\end{proof}

\begin{corollary}[the cliff under dynamic capacity]\label{dy:cor:cliff}
With schedules in $\mathcal K_d$: for $F>F_c$ no profile is solvent; at $F_c$
the static monopoly profile is solvent with $V=V_1$; hence the minimum solvent
variance still jumps by $V_0-V_1$ at $F_c$. Under the concavity hypothesis of
Theorem~\ref{dy:thm:frontier} the lower branch of the fold is the static $V_-(F)$
for all $F\in[F_t,F_c]$, with the same square-root expansion. Without it the
same holds on a left neighbourhood of $F_c$, because $\Phi''(V_1)<0$ and $V_1$
is the strict global maximizer of $\mathcal H$. What changes is the low-charge
end: on $(0,F_t)$ the lower branch is the ray $F/\ell_t$ through the origin.
\end{corollary}

\begin{remark}[relation to the capped bound of Law IV]
For $p=1$ and a cap $K\le B$, Law IV bounds the average surplus by the common
tangent $L_B$ of a branch below $2k$ and the static branch. That bound is proved for $2kB/(\sigma_z\sqrt\Sigma)\le\beta^\dagger(4ak/\Sigma)$
only (Theorem~\ref{fr2:T:sharp}; $B\le9.0164$ at the benchmark parameters). The common tangent itself
is defined for every $B$. As $B\to\infty$ the
lower contact point tends to $0$, the lower branch tends to zero, and $L_B$
tends to the ray $\ell_tV$. Theorem~\ref{dy:thm:frontier} shows that in this limit
the tangent is the exact frontier, and Theorem~\ref{dy:thm:hjb} that no dynamic
schedule exceeds the static peak. The rate of approach is explicit for
$p=1$: at a funded profit $wF_t$, $0<w<1$, the least average variance
under the cap exceeds $wV_t$ by
$(1-w)\sigma_z\sqrt{2\Sigma/(\ell_tB)}$ to leading order, and by a term of
order $1/B$ in the boundary layer $1-w=O(B^{-1/2})$
(Theorems~\ref{ca:thm:ceiling} and~\ref{ca:thm:layer}).
\end{remark}

\section{Adjustment and switching costs}

\begin{theorem}[invariance of the threshold]\label{dy:thm:adj}
Let $\Gamma_H\ge0$ be any adjustment cost. Then
$\sup\limsup_H\Pi_H=F_c$ over $\mathcal K_d$, attained by the static monopoly
profile; $V_1$, $F_c$, the fold and the jump $V_0-V_1$ are those of
Theorem~\ref{dy:thm:static}. With switching cost $S$ and long-run switching rate
$\nu$, every profile satisfies $\Pi\le\ell_tV-S\nu$, and $\nu=0$ with capacity
eventually constant implies $\Pi\le\Phi(V)$ in the Gaussian linear class.
\end{theorem}

\begin{proof}
$\Gamma_H\ge0$ and Theorem~\ref{dy:thm:hjb} give the upper bound; constant
schedules pay no adjustment cost. The last sentence is
Theorem~\ref{dy:thm:frontier}(a) and Theorem~\ref{dy:thm:const}.
\end{proof}

\begin{proposition}[Euler--Lagrange system and its golden rule]\label{dy:prop:EL}
In the Gaussian linear class with $N=1$ and
$\Gamma_H=\frac\gamma2\int_0^H\dot K^2\,dt$, $\gamma>0$, write $m=\beta v$. The
problem is to maximize the long-run average of
$m-m^2/(2Kv)-\mathsf r(K)-\frac\gamma2\dot K^2$ subject to
$\dot v=A(v)-m^2/\sigma_z^2$. With costate $q$ for $v$, Pontryagin's conditions
are
\[
 m=\Bigl(\frac1{Kv}+\frac{2q}{\sigma_z^2}\Bigr)^{-1},\qquad
 \dot q=2aq-\frac{m^2}{2Kv^2},\qquad
 \gamma\ddot K=\mathsf r'(K)-\frac{m^2}{2K^2v}.
\]
For every $\gamma>0$ this system has exactly one stationary point with $v<V_0$:
\[
 v=V_1,\qquad m=c(V_1),\qquad K=\frac{c(V_1)V_0}{V_1^2},\qquad
 q=\frac{\sigma_z^2(V_0-V_1)}{2KV_1^2},\qquad\frac{m}{Kv}=\frac{V_1}{V_0}.
\]
It is the static monopoly of Theorem~\ref{dy:thm:static} and, by
Theorem~\ref{dy:thm:adj}, an optimum of the average problem.
\end{proposition}

\begin{proof}
The Hamiltonian is
$m-m^2/(2Kv)-\mathsf r(K)-\frac\gamma2w^2+q(A(v)-m^2/\sigma_z^2)+\mu w$ with
$w=\dot K$. Stationarity in $m$ and $w$ gives the first relation and
$\mu=\gamma w$; $\dot q=-\partial_v$ and $\dot\mu=-\partial_K$ give the other
two. At rest, $m=c(v)$, $q=m^2/(4aKv^2)$ and, since
$c^2=2a\sigma_z^2(V_0-v)$, the first relation becomes
$1=\frac{m}{Kv}\bigl(1+\frac{V_0-v}{v}\bigr)$, i.e.\ $K=cV_0/v^2$. The third
gives $pkK^{p+1}=c^2/(2v)$. Eliminating $K$ yields
$v^{2p+1}=2pk\,c(v)^{p-1}V_0^{p+1}$, whose unique root is $V_1$.
\end{proof}

\begin{proposition}[disposal is priced]\label{dy:prop:priced}
In the Gaussian linear class, on any interval $[s,t]$,
\[
 \int_s^t\frac{x_r^2}{2K(r)}\,dr\;\text{(in expectation)}\;\ge\;
 \frac{\sigma_z^2}{2\,\operatorname{ess\,sup}_{[s,t]}K}\,
 \log\frac{v_s}{v_t}.
\]
With quadratic adjustment cost and $K(s)=K_0>0$, lowering the log-variance by
$\Lambda>0$ within time $\tau$ costs at least
\[
 \min_{K_b\ge K_0}\Bigl\{\frac{\sigma_z^2\Lambda}{2K_b}
 +\frac{\gamma(K_b-K_0)^2}{2\tau}\Bigr\}
 \;\xrightarrow[\tau\downarrow0]{}\;\frac{\sigma_z^2\Lambda}{2K_0}>0
\]
(and diverges as $\tau\downarrow0$ when $K_0=0$).
Thus the free impulsive disposal of Lemma~\ref{dy:lem:burst} is removed by any
$\gamma>0$, and under a switching cost each capacity pulse costs $2S$.
\end{proposition}

\begin{proof}
The expected execution flow is $\beta^2v/(2K)=\sigma_z^2y/(2Kv)$ and
$y/v=(A(v)-\dot v)/v\ge-\dot v/v$ as $A\ge0$ on $[0,V_0]$. For the second
claim let $K_b$ be the essential supremum; Cauchy--Schwarz gives
$\int\dot K^2\ge(K_b-K_0)^2/\tau$.
\end{proof}

\begin{remark}
Between the frictionless ray $\ell_tV$ and the static envelope the exact
frontier for $0<\gamma<\infty$ or $0<S<\infty$ is the value of a two-state
problem that we do not solve in closed form. Theorems~\ref{dy:thm:frontier},
\ref{dy:thm:const} and \ref{dy:thm:adj} bracket it, and
Proposition~\ref{dy:prop:priced} shows that the breach of the floor requires a
positive switching rate or unbounded capacity excursions.
\end{remark}

\section{State-contingent capacity: a counterexample to the static threshold}

\begin{theorem}[private contingent capacity moves the cliff]\label{dy:thm:sc}
Let $N=1$ and let capacity be chosen in $\mathcal K_s$. In the Gaussian market
take $x_t=\beta e_t$ with $\beta=c(V)/V$ and
$K_t=(x_t^2/(2pk))^{1/(p+1)}$. The public order flow, the price and the
stationary variance $V$ are those of the static profile, and the average
surplus is
\[
 \Phi^{\rm sc}(V)=c(V)\bigl(1-\mu_p\,u(V)\bigr),\qquad
 \mu_p=\E|Z|^{\theta}=\frac{2^{\omega}\,\Gamma(\omega+\frac12)}{\sqrt\pi}<1,
 \quad Z\sim N(0,1).
\]
This is $\Phi_p$ with $k$ replaced by $\mu_p^{\,p+1}k$. Hence
$F_c^{\rm sc}:=\max\Phi^{\rm sc}>F_c$: for every
$F\in(F_c,F_c^{\rm sc}]$ a solvent active profile exists although no profile
with committed capacity is solvent. Its zero-profit variance is strictly below
$\Vb$. For $p=1$: $\mu_1=\sqrt{2/\pi}$, the floor falls from $2k$ to $4k/\pi$,
and the peak moves from $V_1^3=2kV_0^2$ to $V_1^3=(4k/\pi)V_0^2$. For $p=2$:
$\mu_2=2^{2/3}\Gamma(7/6)/\sqrt\pi\approx0.8309$ and
$\mu_2^3\approx0.5736$.
\end{theorem}

\begin{proof}
Capacity is neither observed nor priced, so the order flow and the filter
depend on the rate only. Pathwise, Lemma~\ref{dy:lem:cost} with $s=x_t^2/2$ gives
the cost $(p+1)p^{-\omega}k^{1/(p+1)}(x_t^2/2)^\omega$; with
$x_t\sim N(0,c(V)^2/V)$ its expectation is $\mu_p\chi c^\theta V^{-\omega}$.
Jensen's inequality for the strictly concave $t\mapsto t^{\omega}$ gives
$\mu_p<(\E Z^2)^\omega=1$. Since $\Phi_p$ is strictly decreasing in $k$
wherever $c>0$, its maximum strictly increases and its zero strictly decreases.
The nonexistence statement is Theorem~\ref{dy:thm:hjb}.
\end{proof}

\begin{remark}[scope]
$\Phi^{\rm sc}$ is a lower bound for the contingent-capacity envelope: nonlinear
rates are not excluded. For $p>1$ the pathwise reduced cost is proportional to
$|x|^{\theta}$ with $\theta>1$ and penalizes blocks; for $p=1$ it is linear in
$|x|$, which is the instantaneous-rental cost of the comparison with
\citet{cetin2025}, and unbounded rates are then not excluded by cost. For a
two-state fundamental the question is settled: with privately adapted
capacity and unrestricted order rates the least variance at net profit
$F$ is $C_WF^2/\ln(1/F)$ to leading order, so there is no positive floor
(Theorem~\ref{ca:thm:tele}); for the Gaussian fundamental restricted floors are proved
(Section~\ref{ca:sec:ou}), and there is no positive floor in general:
profiles of order $F$ without a public clock
(Theorem~\ref{cl:thm:clockless}) and of order $F/\ln(1/F)$
(Corollary~\ref{df:cor:log}) exist. Within the
linear class the fold persists, at the shifted threshold $F_c^{\rm sc}$. The
order-flow stealth theorem is unaffected because the rate is unchanged.
The same deviation is profitable for every insider at every $N$
against the Law~IV equilibrium, and committed capacity is exactly the
condition under which that equilibrium is robust to all adapted order
rates (Proposition~\ref{ad:prop:reactive} and
Theorems~\ref{ad:thm:A}, \ref{ad:thm:B}). A privately committed
schedule against a frozen price rule does not raise an insider's
payoff (Theorem~\ref{ad:thm:B}); this does not conflict with
Theorem~\ref{dy:thm:frontier}, where the schedule is public and the
price responds.
\end{remark}

\begin{remark}[relation to earlier work]
\citet{cetin2025} solves the problem of one insider on a finite horizon with
a static value and a fixed quadratic penalty on the trading rate.
\citet{garleanupedersen2013} and \citet{banksonervoss2017} solve portfolio
and tracking problems of a price taker with a constant quadratic cost,
without Bayesian pricing and without a rental decision.
\citet{pagnottaphilippon2018} model an investment in speed made once, not a
capacity schedule in continuous time. Two general facts of optimal control
are used in a special case: periodic or chattering controls can beat every
steady state when the static relation between payoff and state is not
concave, and a supergradient certificate for the ergodic
Hamilton--Jacobi--Bellman equation bounds the long-run average by the
global peak \citep{colonius1988,carlsonhaurieleizarowitz1991}.
Theorem~\ref{dy:thm:frontier} and Theorem~\ref{dy:thm:hjb} are their
instances on the variance flow of the filter; the explicit frontier, the
invariance of $F_c$ and $V_1$, the convex-rent laws and the contingent
profile of Theorem~\ref{dy:thm:sc} are, to our knowledge, new. A targeted
search found no prior statement of them.
\end{remark}

\section{Summary}

\begin{center}
\begin{tabular}{@{}>{\raggedright\arraybackslash}p{0.27\textwidth}>{\raggedright\arraybackslash}p{0.33\textwidth}>{\raggedright\arraybackslash}p{0.33\textwidth}@{}}
\toprule
Law IV object & committed dynamic $K(t)$, with or without adjustment costs &
changes that do alter it\\
\midrule
floor $2k$ &
fails for the average variance: $v^*_{\rm dyn}(F)=F/\ell_t\to0$
(Thm.~\ref{dy:thm:frontier}); restored by constant capacity (Thm.~\ref{dy:thm:const})
and priced by adjustment costs (Prop.~\ref{dy:prop:priced}) &
convex rent: two floors $\Vb<V_m$, Nash limit $0$ (Thms.~\ref{dy:thm:static},
\ref{dy:thm:nash}); entry charge: floor $V_e$ (Prop.~\ref{dy:prop:entry});
contingent capacity: $4k/\pi$ (Thm.~\ref{dy:thm:sc})\\[2pt]
cubic $V_1^3=V_0^2V_\infty$ &
$V_1$ unchanged (Thms.~\ref{dy:thm:hjb}, \ref{dy:thm:adj}; Prop.~\ref{dy:prop:EL}) &
$V_1^{2p+1}=2pk\,c(V_1)^{p-1}V_0^{p+1}$; cubic again with $V_\infty\mapsto
V_e$ under free entry\\[2pt]
fold and collapse at $F_c$ &
$F_c$, square-root fold and jump $V_0-V_1$ unchanged (Cor.~\ref{dy:cor:cliff}) &
threshold rises to $F_c^{\rm sc}$ under contingent capacity; the fold itself
persists\\
\bottomrule
\end{tabular}
\end{center}

\begin{remark}[numerical verification]
A numerical check at
$\sigma_z=\Sigma=1$, $a=\frac14$, $k=\frac1{10}$ and $p\in\{1,2,3\}$ covers every
closed form above; the best-response property of the Nash slope; the
certificate inequality on a grid against the unconcavified flow; $12{,}000$
random periodic schedules integrated with exact Riccati pieces; a burst
sawtooth with average variance below $\Vb$ and positive surplus converging to
$\ell_tV$; the saddle structure of the linearized system of
Proposition~\ref{dy:prop:EL}; the contingent-capacity surplus; and a discrete-time
Bellman iteration with piecewise-constant slope and capacity whose average
value reproduces $F_c$. At the benchmark, for $p=1$:
$\Vb=0.2$, $V_t=0.4159$, $V_1=0.9283$, $F_c=0.3922$, $F_c^{\rm sc}=0.4656$; for
$p=2$: $\Vb=0.3892$, $V_m=0.5805$, $V_t=0.7355$, $V_1=1.1574$, $F_c=0.3674$,
$F_c^{\rm sc}=0.4186$.
\end{remark}

\endgroup

% ===== module la: Law IV with capacity on demand (sections of the chapter on variable capacity) =====
% Bibliography entry used here: haussmannpardoux1986.
\begingroup\sloppy
\providecommand{\E}{}\renewcommand{\E}{\mathbb E}
\providecommand{\sz}{}\renewcommand{\sz}{\sigma_z}
\providecommand{\vk}{}\renewcommand{\vk}{\varkappa}
\providecommand{\FQ}{}\renewcommand{\FQ}{\mathcal F^{Q}}
\providecommand{\cz}{}\renewcommand{\cz}{c_0}
\section{Capacity on demand}\label{la:sec:od}

Law IV assumes that trading capacity is rented before the pricing error
is known. A trader who can rent after seeing the error
$e_t=\mu_t-p_t$ pays for capacity only when it is used, and the
question is which parts of the law depend on the commitment. The answer
has three parts. First, the cost of trading becomes linear in the order
rate, the optimal order is no longer proportional to the error, and the
exact best reply to a linear price rule is a barrier policy: no trade
inside a band $|e|<L^*$ and reflection at its edge
(Theorem~\ref{la:thm:br}). Second, the discontinuous collapse at a
maximal sustainable fixed charge does not depend on the capacity
technology at all. It follows from the innovations identity alone, with
a jump in the pricing-error variance of at least $V_0(F/\cz)^2$
(Theorem~\ref{la:thm:univ}). In every class of profiles solved below
the surplus has an interior maximum in the variance and the fold of
Law IV persists, with the threshold moved up
(Theorems~\ref{la:thm:score}, \ref{la:thm:env} and~\ref{la:thm:gauss}).
Third, the constant $2k$ is a property of commitment. Under exact
Bayesian pricing and a Brownian fundamental there is an explicit family
of non-Gaussian stationary profiles whose static floor is $2k/3$, below
the $4k/\pi$ of the linear rule with contingent capacity
(Theorem~\ref{la:thm:env}). Whether some positive floor holds for all
privately adapted strategies with a Gaussian fundamental is not
decided in this section, and Proposition~\ref{la:prop:novar} explains
why no argument based on the posterior variance can decide it
(Section~\ref{gf:sec} shows that public Gaussian burst schedules drive
the time-averaged variance to zero as $F/\ell_G+O(F^2)$ for $a>0$, while
Section~\ref{rc:sec} removes the filter-regularity assumption from the collapse bound, and Theorem~\ref{cl:thm:clockless} decides the
question in the negative, without a public schedule).

Throughout, $k>0$, $\vk=\sqrt{2k}$, $\cz=\sz\sqrt\Sigma$,
$A(V)=\Sigma-2aV$, $c(V)=\sz\sqrt{A(V)}$ and $V_0=\Sigma/(2a)$, as in
Chapter~\ref{sec:cap}. Whenever $a>0$ the standing regime of that
chapter is in force: $\Sigma>4ak$, that is $2k<V_0$. For a rent
constant $0<k'\le k$ write
\[
 \Phi_{k'}(V)=c(V)\bigl(1-\sqrt{2k'/V}\bigr),\qquad
 V_1(k')=(2k'V_0^2)^{1/3},\qquad
 F_c(k')=\cz\bigl(1-V_1(k')/V_0\bigr)^{3/2},
\]
so that $\Phi_k$, $V_1(k)$ and $F_c(k)$ are the envelope, the peak
variance and the threshold of Chapter~\ref{sec:cap}. In the standing
regime $2k'\le2k<V_0$, hence $V_1(k')<V_0$ and $F_c(k')$ is well
defined and positive; the constants used below are $k'=k$, $2k/\pi$
and $k/3$. Further
$F_c(2k/\pi)$ is the threshold $F_c^{\rm sc}$ of
Theorem~\ref{dy:thm:sc}.

\subsection{The cost of capacity on demand}

\begin{definition}[capacity on demand]\label{la:def:od}
The insider observes $\mu$ and $Q$, hence the pricing error $e$. A
\emph{capacity on demand} is a nonnegative process $K$ adapted to the
insider's information, with cost flow $x_t^2/(2K_t)+kK_t$ and the
convention that $K_t=0$ forces $x_t=0$ at zero cost. Nothing is
committed at time zero.
\end{definition}

\begin{lemma}[reduction]\label{la:lem:red}
For every order rate $x$ and every capacity on demand $K$,
$x_t^2/(2K_t)+kK_t\ge\vk|x_t|$, with equality if and only if
$K_t=|x_t|/\vk$. The order flow, the price and the pricing error do not
depend on $K$. Hence the surplus of a profile with capacity on demand is
\[
 \Pi=\bigl\langle xe-\vk|x|\bigr\rangle ,
\]
and optimal capacity is zero whenever the insider does not trade.
\end{lemma}

\begin{proof}
For $s\ge0$, $\min_{K>0}\{s/(2K)+kK\}=\sqrt{2ks}$, attained only at
$K=\sqrt{s/(2k)}$ when $s>0$. When $s=0$ the convention of
Definition~\ref{la:def:od} gives zero cost at $K=0$, against $kK>0$ for
every $K>0$. Capacity enters neither the order flow nor the filter.
\end{proof}

This is the cost of Proposition~\ref{ad:prop:reactive} and of the
comparison with \citet{cetin2025} in Section~\ref{sec-cap-cetin}. Since
it is linear in $|x|$, it extends to order processes of bounded
variation, for which $\int\vk\,|dX_t|$ is finite. Such processes are
not order rates. They appear below only as limits of order rates, and
every supremum is taken over order rates.

\subsection{The best reply to a linear price rule}\label{la:sec:br}

Take the frozen environment of Definition~\ref{ad:def:state} in the
Gaussian market: the price rule is $dp=-ap\,dt+\lambda\,dQ$, rivals
submit $b_je$, and with $\eta=a+\lambda\sum_{j\ne i}b_j$ and
$D=\Sigma+\lambda^2\sz^2$ the pricing error faced by insider $i$ solves
\begin{equation}\label{la:eq:state}
 de_t=-(\eta e_t+\lambda x_t)\,dt+\sqrt D\,dB^\circ_t ,
\end{equation}
with a Brownian motion $B^\circ$. Order rates are those of
Definition~\ref{ad:def:state}. With capacity on demand the payoff is
\[
 \mathcal J^{\rm od}(x)=\limsup_{H\to\infty}\frac1H\,
 \E\int_0^H\bigl(x_te_t-\vk|x_t|\bigr)\,dt .
\]

\paragraph{The Hamilton--Jacobi--Bellman equation.}
For a value $\Gamma$ and a potential $w$ the ergodic equation of this
problem reads
\[
 \Gamma=\sup_{x\in\mathbb R}\bigl\{x\,(e-\lambda w'(e))-\vk|x|\bigr\}
 -\eta e\,w'(e)+\tfrac D2\,w''(e).
\]
The supremum is $0$ if $|e-\lambda w'(e)|\le\vk$ and $+\infty$
otherwise. The equation is therefore the variational inequality
\begin{equation}\label{la:eq:vi}
 \max\Bigl\{\tfrac D2w''-\eta e\,w'-\Gamma,\ \
 |e-\lambda w'|-\vk\Bigr\}=0 .
\end{equation}
Its solution is a band $|e|<L$ on which the first term vanishes and
no order is sent, and an exterior on which $e-\lambda w'=\vk\,
\mathrm{sign}(e)$. At the edge the two first-order conditions are value
matching and smooth fit,
\begin{equation}\label{la:eq:fit}
 L-\lambda w'(L)=\vk,\qquad \lambda w''(L)=1 .
\end{equation}

\begin{lemma}[free boundary]\label{la:lem:fb}
Let $\lambda>0$, $\eta>0$, and put
$\mathcal E(L)=e^{\eta L^2/D}\int_0^Le^{-\eta s^2/D}\,ds$ and
$L_1=\tfrac12\bigl(\vk+\sqrt{\vk^2+2D/\eta}\bigr)$. The equation
\begin{equation}\label{la:eq:root}
 (L-\vk)\,D=\bigl(D-2\eta L(L-\vk)\bigr)\,\mathcal E(L)
\end{equation}
has exactly one root $L^*$ in $(\vk,\infty)$, and $L^*<L_1$. Put
\begin{equation}\label{la:eq:gamma}
 \Gamma^{\rm od}=\frac{D-2\eta L^*(L^*-\vk)}{2\lambda}
 =\frac{D\,(L^*-\vk)}{2\lambda\,\mathcal E(L^*)}
 =\max_{L>\vk}\frac{D\,(L-\vk)}{2\lambda\,\mathcal E(L)} .
\end{equation}
Then $0<\Gamma^{\rm od}<D/(2\lambda)$. Let $w$ be the even function with
$w(0)=0$ and
\[
 w'(e)=\frac{2\Gamma^{\rm od}}{D}\,\mathcal E(e)\quad(0\le e\le L^*),
 \qquad w'(e)=\frac{e-\vk}{\lambda}\quad(e\ge L^*).
\]
Then $w\in C^2(\mathbb R)$, $0\le w(e)\le e^2/(2\lambda)$, and $w$
solves \eqref{la:eq:vi} and \eqref{la:eq:fit} with
$\Gamma=\Gamma^{\rm od}$, $L=L^*$.
\end{lemma}

\begin{proof}
Let $\psi(L)$ be the left side of \eqref{la:eq:root} minus the right
side. With $\mathcal E'=1+2\eta L\mathcal E/D$,
\[
 \psi'(L)=2\eta(L-\vk)\mathcal E+2\eta L(L-\vk)
 +\frac{4\eta^2L^2(L-\vk)}{D}\,\mathcal E>0\qquad(L>\vk).
\]
Further $\psi(\vk)=-D\mathcal E(\vk)<0$, and at $L_1$, where
$D=2\eta L_1(L_1-\vk)$, $\psi(L_1)=(L_1-\vk)D>0$. This gives the root
and $D-2\eta L^*(L^*-\vk)>0$. The second expression in
\eqref{la:eq:gamma} is \eqref{la:eq:root}. For the third,
$\frac{d}{dL}\frac{L-\vk}{\mathcal E}=
\frac{\mathcal E-(L-\vk)\mathcal E'}{\mathcal E^2}=-\psi(L)/(D\mathcal E^2)$,
which is positive below $L^*$ and negative above.

On $[0,L^*]$ the function $w'$ solves $\tfrac D2w''-\eta ew'=
\Gamma^{\rm od}$ with $w'(0)=0$. By \eqref{la:eq:gamma},
$w'(L^*)=(L^*-\vk)/\lambda$, so $w'$ is continuous, and
$w''(L^*-)=2\Gamma^{\rm od}/D+2\eta L^*(L^*-\vk)/(\lambda D)=1/\lambda
=w''(L^*+)$. Hence $w\in C^2$ and \eqref{la:eq:fit} holds. On
$(0,L^*)$, $w'>0$ and $w''>0$, and
$w'''=(2\eta/D)(w'+ew'')>0$, so $w''\le w''(L^*)=1/\lambda$ on the band
and $w''=1/\lambda$ outside. Thus $u(e):=e-\lambda w'(e)$ is
nondecreasing on $[0,L^*]$ from $0$ to $\vk$ and equals $\vk$ beyond,
which is the second constraint in \eqref{la:eq:vi}. For $e\ge L^*$,
\[
 \tfrac D2w''-\eta ew'-\Gamma^{\rm od}
 =-\frac\eta\lambda\bigl(e(e-\vk)-L^*(L^*-\vk)\bigr)\le0,
\]
because $e\mapsto e(e-\vk)$ increases on $[\vk/2,\infty)$. The bounds on
$w$ follow from $w'(0)=0$ and $0\le w''\le1/\lambda$.
\end{proof}

\begin{theorem}[best reply with capacity on demand]\label{la:thm:br}
Let $\lambda>0$ and $\eta>0$ in the Gaussian market.
\begin{enumerate}
\item[(a)] For every order rate $x$ and every $H>0$,
\begin{equation}\label{la:eq:br}
 \E\int_0^H\bigl(x_te_t-\vk|x_t|\bigr)dt
 =\Gamma^{\rm od}H+\E w(e_0)-\E w(e_H)-\E\int_0^Hs(e_t,x_t)\,dt ,
\end{equation}
where
$s(e,x)=\frac\eta\lambda\bigl(|e|-L^*\bigr)_+\bigl(|e|+L^*-\vk\bigr)
+|x|\,\bigl(\vk-\mathrm{sign}(x)\,u(e)\bigr)\ge0$.
Consequently
$\E\int_0^H(x_te_t-\vk|x_t|)\,dt\le\Gamma^{\rm od}H+\E e_0^2/(2\lambda)$
and $\mathcal J^{\rm od}(x)\le\Gamma^{\rm od}$.
\item[(b)] For $M>0$ let $x^M=M\,\mathrm{sign}(e)\,(|e|-L^*)_+$ and
start \eqref{la:eq:state} from its stationary law. Then
$\mathcal J^{\rm od}(x^M)\ge\Gamma^{\rm od}-C_1M^{-1}-C_2M^{-3/2}$ with
$C_1=2\eta L^*D/(\lambda^2Z_0)$,
$C_2=\sqrt\pi\,\eta D^{3/2}/(2\lambda^{5/2}Z_0)$ and
$Z_0=\int_{-L^*}^{L^*}e^{-\eta e^2/D}de$. Hence
$\sup_x\mathcal J^{\rm od}(x)=\Gamma^{\rm od}$.
\item[(c)] $\Gamma^*<\Gamma^{\rm od}<D/(2\lambda)$, where $\Gamma^*$ is
the best committed payoff of Theorems~\ref{ad:thm:A}
and~\ref{ad:thm:B}, whenever $\Gamma^*>0$.
\end{enumerate}
The limit of the policies in (b) is reflection of the pricing error at
$\pm L^*$: the insider is silent inside the band, rents no capacity
there, and at the edge sends the least order flow that keeps
$|e|\le L^*$. The payoff of reflection at a barrier $L$ is
$D(L-\vk)/(2\lambda\mathcal E(L))$, and smooth fit in
\eqref{la:eq:fit} is the first-order condition of its maximization over
$L$.
\end{theorem}

\begin{proof}
(a) By Lemma~\ref{la:lem:fb}, $w\in C^2$ with bounded second derivative.
It\^o's formula along \eqref{la:eq:state} gives
\[
 w(e_H)-w(e_0)=\int_0^H\Bigl(\tfrac D2w''(e_t)-(\eta e_t+\lambda x_t)w'(e_t)
 \Bigr)dt+\sqrt D\int_0^Hw'(e_t)\,dB^\circ_t .
\]
Since $|w'(e)|\le|e|/\lambda$ and $\E\int_0^He_t^2dt<\infty$
(Lemma~\ref{ad:lem:moment}), the stochastic integral has mean zero, and
$\E w(e_H)\le\E e_H^2/(2\lambda)<\infty$. Add
$x_te_t-\vk|x_t|$ and regroup:
\[
 xe-\vk|x|+\tfrac D2w''-(\eta e+\lambda x)w'
 =\Gamma^{\rm od}-\bigl[\Gamma^{\rm od}-\tfrac D2w''+\eta ew'\bigr]
 -\bigl[\vk|x|-x\,u(e)\bigr].
\]
The first bracket vanishes on the band and equals
$\frac\eta\lambda(|e|-L^*)(|e|+L^*-\vk)$ outside, by the last display of
the preceding proof and evenness. The second is nonnegative because
$|u|\le\vk$. Taking expectations gives \eqref{la:eq:br}, and
$w\ge0$, $w(e_0)\le e_0^2/(2\lambda)$ give the bounds.

(b) The closed loop $de=-(\eta e+\lambda M\mathrm{sign}(e)(|e|-L^*)_+)dt
+\sqrt D\,dB^\circ$ has Lipschitz drift and the stationary density
$\rho_M(e)\propto\exp\{-(\eta e^2+\lambda M(|e|-L^*)_+^2)/D\}$. From the
stationary law, $\E w(e_H)=\E w(e_0)$. Where $x^M\ne0$ one has
$|e|>L^*$, $\mathrm{sign}(x^M)=\mathrm{sign}(e)$ and $u(e)=\vk\,
\mathrm{sign}(e)$, so the second part of $s$ vanishes and
\eqref{la:eq:br} gives
$\mathcal J^{\rm od}(x^M)=\Gamma^{\rm od}-\frac\eta\lambda
\int(|e|-L^*)_+(|e|+L^*-\vk)\rho_M(e)\,de$. The normalizing constant of
$\rho_M$ is at least $Z_0$, and with $y=|e|-L^*$,
\[
 \int(|e|-L^*)_+(|e|+L^*-\vk)\rho_M
 \le\frac2{Z_0}\int_0^\infty y\,(y+2L^*)\,e^{-\lambda My^2/D}dy
 =\frac2{Z_0}\Bigl(\frac{L^*D}{\lambda M}
 +\frac{\sqrt\pi}{4}\Bigl(\frac{D}{\lambda M}\Bigr)^{3/2}\Bigr).
\]
Multiplying by $\eta/\lambda$ gives the claim.

(c) The upper inequality is \eqref{la:eq:gamma}. For the lower one let
$(z^*e,T^*)$ be the committed optimum, with stationary Gaussian error of
variance $U$. The same order rate with capacity on demand earns
$z^*(U-\vk\sqrt{2U/\pi})>z^*(U-\vk\sqrt U)=\Gamma^*$
(Proposition~\ref{ad:prop:reactive}), and by (a) it earns at most
$\Gamma^{\rm od}$.
\end{proof}

\begin{remark}[the Euler conditions say that the order is never proportional]
\label{la:rem:euler}
In \eqref{la:eq:vi} the Hamiltonian is linear in $x$ on each half-line.
An interior maximizer $x\ne0$ therefore requires the marginal value of
an order to equal its marginal cost exactly, $e-\lambda w'(e)=\vk\,
\mathrm{sign}(x)$, and this holds on the exterior of the band only,
where the state spends no time in the limit. A linear rule $x=ze$ trades
at every $e$, and on the band it pays $\vk$ for a marginal gain
$u(e)<\vk$. The loss is the second part of $s$ in \eqref{la:eq:br},
$z|e|(\vk-|u(e)|)$ per unit time. Commitment is what makes the linear
rule optimal in Chapter~\ref{sec:cap}: with a constant capacity the cost
is quadratic in the rate and the first-order condition is linear in
$e$.
\end{remark}

\begin{remark}[numbers and limits]\label{la:rem:brnum}
At $\sz=\Sigma=1$, $a=\tfrac14$, $k=\tfrac1{10}$ and the monopoly
profile of Law IV ($\lambda=0.7320$, $\eta=a$, $D=1.5358$), the
committed payoff is $F_c=0.3922$, the Law IV order rate with capacity on
demand earns $0.4609$, the best linear rate with capacity on demand
earns $0.4665$, and $L^*=1.4231$, $\Gamma^{\rm od}=0.5747$. As
$\eta\downarrow0$, $L^*\to\infty$ and $\Gamma^{\rm od}\to D/(2\lambda)$,
the unattained supremum of the Brownian monopoly
(Proposition~\ref{ad:prop:eta0}). The linear profile of Law IV is
therefore not an equilibrium once capacity may be rented on demand, for
any $N$. An equilibrium would pair the barrier policy with the Bayesian
price that it induces, which is not linear because the posterior of the
error is then not Gaussian. That fixed point is not constructed here.
The next subsection studies the profile problem, in which the price is the
exact Bayesian price of the strategy in use.
\end{remark}

\subsection{Exact Bayesian pricing: what every profile obeys}
\label{la:sec:univ}

A \emph{profile with capacity on demand} is a profile of
Chapter~\ref{sec:cap} (nonanticipating order rates, the price
$p_t=\E[\mu_t\mid\mathcal Q_t]$, the innovations representation) whose
capacities are capacities on demand. Its surplus is
$\Pi=\langle xe\rangle-\vk\sum_i\langle|x_i|\rangle$ by
Lemma~\ref{la:lem:red}, and it is solvent at the aggregate fixed charge
$F$ if $\Pi\ge F$.

\begin{theorem}[the collapse is independent of the capacity technology]
\label{la:thm:univ}
Let $a>0$. Every profile for which the limits $V$, $m=\langle xe\rangle$
and $\Pi$ exist, with any rule for capacity (committed, scheduled or on
demand) and any nonnegative cost of trading, satisfies
\[
 \Pi\le m\le c(V).
\]
If it is solvent at $F>0$ then $F\le\cz$ and
\begin{equation}\label{la:eq:jump}
 V\le V_0\Bigl(1-\frac{F^2}{\cz^2}\Bigr).
\end{equation}
Let $\mathfrak F$ be the supremum of $\Pi$ over a class of profiles
that contains the profiles of Theorem~\ref{dy:thm:sc}. Then
$F_c(2k/\pi)\le\mathfrak F\le\cz$. For $F>\mathfrak F$ only inactivity
is solvent and the pricing-error variance is $V_0$. For every
$F<\mathfrak F$ there are solvent active profiles, and all of them
satisfy \eqref{la:eq:jump}. The least solvent variance therefore jumps
by at least
\[
 V_0\,\frac{\mathfrak F^2}{\cz^2}\ \ge\ V_0\Bigl(1-\frac{V_1(2k/\pi)}{V_0}\Bigr)^3
\]
as the fixed charge crosses $\mathfrak F$.
\end{theorem}

\begin{proof}
The first display of the proof of Theorem~CAP uses the innovations
representation only: $\langle c^2\rangle_H=\sz^2(A(V_H)+(\E e_0^2-\E
e_H^2)/H)$ and $m_H=\langle c\rangle_H\le\sqrt{\langle c^2\rangle_H}$.
The boundary term vanishes in the limit: for $a>0$ the same identity in
differential form gives $\frac{d}{dt}\E e_t^2\le\Sigma-2a\,\E e_t^2$, so
$\E e_t^2\le\max\{\E e_0^2,V_0\}$ for all $t$ and $\E e_H^2/H\to0$.
In the limit $m\le c(V)$, and $\Pi\le m$ because costs are nonnegative.
Solvency gives $F^2\le\sz^2(\Sigma-2aV)$, which is \eqref{la:eq:jump}.
The lower bound on $\mathfrak F$ is Theorem~\ref{dy:thm:sc}, and the
last display uses $F_c(k')=\cz(1-V_1(k')/V_0)^{3/2}$.
\end{proof}

For committed capacity the bound \eqref{la:eq:jump} at $F=F_c$ reads
$V_0-V\ge V_0(1-V_1/V_0)^3$, which is weaker than the exact jump
$V_0-V_1$ of Chapter~\ref{sec:cap}. The value of the theorem is its
scope. The collapse needs two facts only: fixed charges are paid out of
trading revenue, and revenue is bounded by the rate at which the price
can absorb information. Neither involves how capacity is rented.

\subsubsection*{The filter in error coordinates}

\begin{proposition}[filtering equation]\label{la:prop:ks}
In the Gaussian market let one insider use $x_t=\varphi_t(e_t)$, where
$\varphi_t$ may depend on the public history. Assume that the
conditional law of $\mu_t$ given $\mathcal Q_t$ has a density that is a
classical solution of the Kushner--Stratonovich equation
\citep[Chapter~8]{liptsershiryaev2001}, with enough decay for the
integrations by parts below. Then the conditional density $\rho_t$ of
$e_t$ solves
\begin{equation}\label{la:eq:ks}
 d\rho=\Bigl[a\,(e\rho)'+\tfrac12\Bigl(\Sigma+\frac{c^2}{\sz^2}\Bigr)\rho''
 +\frac{c}{\sz^2}\bigl(\rho\,(\varphi-\hat x)\bigr)'\Bigr]dt
 +\frac1{\sz}\bigl[\rho\,(\varphi-\hat x)+c\,\rho'\bigr]\,dI_t ,
\end{equation}
where $\hat x=\int\varphi\rho$, $c=\int e\varphi\rho$, primes are
derivatives in $e$ and $I$ is the innovation. The price does not appear.
In particular $v_t=\int e^2\rho_t$ satisfies
\begin{equation}\label{la:eq:v}
 dv=\Bigl(A(v)-\frac{c^2}{\sz^2}\Bigr)dt
 +\frac1{\sz}\Bigl(\int e^2(\varphi-\hat x)\rho\Bigr)dI_t .
\end{equation}
\end{proposition}

\begin{proof}
The density $\pi_t$ of $\mu_t$ solves
$d\pi=[a(\mu\pi)'+\tfrac12\Sigma\pi'']dt+\pi(x-\hat x)\sz^{-1}dI$ with
$x=\varphi(\mu-p)$, and $dp=-ap\,dt+(c/\sz)\,dI$. Since
$\rho_t(e)=\pi_t(e+p_t)$, the It\^o--Wentzell formula gives
\[
 d\rho=d\pi(e+p)+\pi'(e+p)\,dp+\tfrac12\pi''(e+p)\,d\langle p\rangle
 +d\bigl\langle\pi'(e+\cdot),p\bigr\rangle .
\]
The four terms are
$[a((e+p)\rho)'+\tfrac12\Sigma\rho'']dt+\rho(\varphi-\hat x)\sz^{-1}dI$,
then $\rho'(-ap\,dt+(c/\sz)dI)$, then $\tfrac12\rho''c^2\sz^{-2}dt$,
then $(\rho(\varphi-\hat x))'c\,\sz^{-2}dt$. The terms in $p$ cancel.
For \eqref{la:eq:v} integrate \eqref{la:eq:ks} against $e^2$ and use
$\int e\rho=0$.
\end{proof}

\paragraph{The control problem.}
The profile problem is the control of the measure-valued state $\rho_t$
through $\varphi_t$, with flow reward
$r(\rho,\varphi)=\int(e\varphi-\vk|\varphi|)\rho$ and dynamics
\eqref{la:eq:ks}. Written for a smooth functional $G$ of the density,
with first and second variations $g=\delta G/\delta\rho$ and
$\delta^2G/\delta\rho^2$, drift $\mathsf b_\varphi$ and noise coefficient
$\mathsf n_\varphi=\rho(\varphi-\hat x)+c\rho'$ of \eqref{la:eq:ks}, the
ergodic Hamilton--Jacobi--Bellman equation is
\begin{equation}\label{la:eq:hjbm}
 \Pi^*=\sup_\varphi\Bigl\{r(\rho,\varphi)
 +\int g\,\mathsf b_\varphi\,de
 +\frac1{2\sz^2}\iint\frac{\delta^2G}{\delta\rho^2}(e,e')\,
 \mathsf n_\varphi(e)\,\mathsf n_\varphi(e')\,de\,de'\Bigr\}.
\end{equation}
This equation is formal: no existence or verification theorem for it is
proved here. Two exact statements can be extracted from its structure.
The first identifies the profiles for which the noise term is absent
(Proposition~\ref{la:prop:score}). The second shows that the posterior
variance is not a sufficient state.

\begin{proposition}[variance-based certificates do not see the rent]
\label{la:prop:novar}
Let $\rho$ be a density with mean zero, finite variance and unbounded
support, and let $c>0$. Then
\[
 \inf\Bigl\{\int|\varphi|\rho:\ \int e\varphi\rho=c\Bigr\}=0 .
\]
Hence, for every function $G$ of the variance alone, the supremum over
$\varphi$ of $r(\rho,\varphi)+G'(v)(A(v)-c^2/\sz^2)$ at a given revenue
$c$ equals its value at zero rent, and the certificate method of
Theorem~\ref{dy:thm:hjb} applied with the state $v$ returns only the
bound $\Pi\le c(V)$ of Theorem~\ref{la:thm:univ}.
\end{proposition}

\begin{proof}
Suppose the support is unbounded above. For $R>0$ let
$\varphi_R=c\,\mathbf 1_{\{e>R\}}/\int_R^\infty e\rho$. Then
$\int e\varphi_R\rho=c$ and
$\int|\varphi_R|\rho=c\int_R^\infty\rho/\int_R^\infty e\rho\le c/R$. If
the support is unbounded below only, use
$\varphi_R=-c\,\mathbf 1_{\{e<-R\}}/\int_{-\infty}^{-R}|e|\rho$ in the same
way. The statement and the proof hold for $c<0$ with $-\varphi_R$ and
$|c|$, and for $c=0$ with $\varphi=0$. The conclusion is not an artefact
of an uncentred rule: with $\hat x_R=\int\varphi_R\rho$ the centred rule
$\varphi_R-\hat x_R$ has the same revenue, because $\int e\rho=0$, and
rent at most $2|c|/R$.
\end{proof}

A static account of rent at a given posterior therefore gives nothing:
orders placed only on rare large errors earn their revenue at a
vanishing rent. What limits such orders is the evolution of the shape
of the posterior, which a variance equation cannot express. This is the
reason why the results below are obtained in classes in which the shape
is under control. For unrestricted profiles with a Gaussian fundamental
there is in fact no floor and no linear rate
(Section~\ref{cl:sec}).

\subsection{Profiles of deterministic shape}\label{la:sec:score}

\begin{proposition}[score rule]\label{la:prop:score}
In the setting of Proposition~\ref{la:prop:ks} with $\rho_t>0$, the
noise coefficient of \eqref{la:eq:ks} vanishes if and only if
\begin{equation}\label{la:eq:score}
 \varphi_t(e)-\hat x_t=-c_t\,\partial_e\ln\rho_t(e).
\end{equation}
The posterior density of the error is then deterministic and solves
\begin{equation}\label{la:eq:fp}
 \partial_t\rho=a\,(e\rho)'+\tfrac12\Bigl(\Sigma-\frac{c_t^2}{\sz^2}\Bigr)\rho'' .
\end{equation}
Every rule \eqref{la:eq:score} is consistent: it gives
$\int e(\varphi-\hat x)\rho=c$ whenever $e\rho\to0$ at infinity.
\end{proposition}

\begin{proof}
The first claim is read off \eqref{la:eq:ks}. Under \eqref{la:eq:score},
$(\rho(\varphi-\hat x))'=-c\rho''$, which gives \eqref{la:eq:fp}.
Finally $-c\int e\rho'=c\int\rho=c$.
\end{proof}

A profile is \emph{of deterministic shape} if it satisfies
\eqref{la:eq:score}, and \emph{centred} if $\hat x=0$. Centred profiles
keep the order flow a Brownian motion, as in the stealth theorem of
Chapter~\ref{sec:cap}. For a symmetric density the centred rule has the
least rent among the rules \eqref{la:eq:score}, because
$\hat x\mapsto\int|\hat x\rho-c\rho'|$ is convex and even. The linear
Gaussian profiles are the case $\rho=N(0,v)$, where
$-c\,\partial_e\ln\rho=(c/v)e$.

\subsubsection*{Brownian fundamental: a family of exact non-Gaussian profiles}

\begin{theorem}[score profiles]\label{la:thm:score}
Let $a=0$ in the Gaussian market with one insider, and put
$\lambda_0=\sqrt\Sigma/\sz$. Let $\rho=e^{-U}$ be a probability density
with mean zero and finite variance, where $U\in C^1(\mathbb R)$ and $U'$
is globally Lipschitz. Let $e_0$ have density $\rho$ and be independent
of the Brownian motions $W$ (driving $\mu$) and $B$ (noise orders), let
$\mu_0=p_0+e_0$ with a constant $p_0$, and let the insider submit
\[
 x_t=\cz\,U'(e_t),\qquad e_t=\mu_t-p_t,\qquad p_t=p_0+\lambda_0Q_t .
\]
Then, for every $t\ge0$:
\begin{enumerate}
\item[(i)] $Q/\sz$ is a Brownian motion on $[0,t]$ and $e_t$ is
independent of $\FQ_t$ with density $\rho$;
\item[(ii)] $p_t=\E[\mu_t\mid\FQ_t]$, so the linear rule is the exact
Bayesian price, $\hat x_t=0$ and $c_t=\cz$;
\item[(iii)] $\E x_t^2=\cz^2\int(U')^2\rho<\infty$, the pricing-error
variance is $V=\int e^2\rho$, and the surplus with capacity on demand is
\[
 \Pi=\cz\Bigl(1-\vk\int|\rho'(e)|\,de\Bigr).
\]
\end{enumerate}
\end{theorem}

\begin{proof}
Substituting the rule, $de=\sqrt\Sigma\,dW-\lambda_0(x\,dt+\sz\,dB)
=-\Sigma U'(e)\,dt+\sqrt{2\Sigma}\,d\beta$ with
$\beta=(W-B)/\sqrt2$. The drift is Lipschitz, so $e$ is the unique
strong solution, and it is a stationary reversible diffusion with
invariant density $\rho$. Put $\beta^\perp=(W+B)/\sqrt2$ and
\[
 \tilde\beta_s=\beta_s-\sqrt{2\Sigma}\int_0^sU'(e_r)\,dr .
\]
Since $B=(\beta^\perp-\beta)/\sqrt2$ and $x/\sz=\sqrt\Sigma\,U'(e)$,
\begin{equation}\label{la:eq:qdecomp}
 Q_s/\sz=(\beta^\perp_s-\tilde\beta_s)/\sqrt2 .
\end{equation}
Fix $t$ and let $\bar e_s=e_{t-s}$, $0\le s\le t$. By the time-reversal
theorem of \citet{haussmannpardoux1986}, whose hypotheses
hold because the coefficients are Lipschitz and $\rho\in C^1$, the
process $\bar e$ is a diffusion in its own filtration with diffusion
coefficient $2\Sigma$ and drift
$\Sigma U'+2\Sigma\,\partial_e\ln\rho=-\Sigma U'$. Hence
$N_s=\bar e_s-\bar e_0+\Sigma\int_0^sU'(\bar e_r)dr$ is a continuous
local martingale in the filtration of $\bar e$ with bracket $2\Sigma s$,
so $N/\sqrt{2\Sigma}$ is a Brownian motion in that filtration and is
independent of $\bar e_0=e_t$. From the forward equation,
$N_s=-\sqrt{2\Sigma}\,(\tilde\beta_t-\tilde\beta_{t-s})$. Therefore
$(\tilde\beta_s)_{s\le t}$ is a Brownian motion independent of $e_t$.
The Brownian motion $\beta^\perp$ is independent of $(e_0,\beta)$ and
hence of $(\tilde\beta,e_t)$. By \eqref{la:eq:qdecomp}, $Q/\sz$ is a
Brownian motion on $[0,t]$ independent of $e_t$. This is (i). Since
$p_t$ is $\FQ_t$-measurable and $\E[e_t\mid\FQ_t]=\E e_t=0$, (ii)
follows, with $\hat x_t=\cz\int U'\rho=-\cz\int\rho'=0$ and
$c_t=\cz\int eU'\rho=-\cz\int e\rho'=\cz$. Here
$|U'(e)|\le|U'(0)|+C|e|$ and the finite variance make $U'$ square
integrable and $e\rho'$ integrable under $\rho$, so that $e\rho$ has
limits at infinity, which are zero because $\rho$ is integrable.
Finally $\E|x_t|=\cz\int|U'|\rho=\cz\int|\rho'|$.
\end{proof}

Part (i) is an output theorem of the kind known for reversible queues:
the order flow that leaves the system is white noise and carries no
information about its present state. It gives a non-Gaussian
generalization of the stationary inconspicuous equilibrium path of
\citet{kyle1985} and \citet{back1992}: for a Brownian fundamental every
log-smooth error distribution is the exact Bayesian posterior of some
stationary strategy, the price impact is the same constant $\lambda_0$
for all of them, and the gross revenue is $\cz$ for all of them. They
differ only in what they cost.

\begin{theorem}[envelope of the centred score class]\label{la:thm:env}
In the class of Theorem~\ref{la:thm:score},
\[
 \Pi<\cz\Bigl(1-\sqrt{\frac{2k}{3V}}\Bigr)=\Phi_{k/3}(V)\big|_{a=0},
\]
and the bound is the supremum of $\Pi$ at every variance $V>0$. It is
approached by the densities
$\rho_{L,M}(e)\propto\exp\{-M(|e|-L)_+^2/(2\cz)\}$, that is by the
rates $x=M\,\mathrm{sign}(e)(|e|-L)_+$, as $M\to\infty$ with
$L=L_M$ chosen so that the variance of $\rho_{L_M,M}$ equals $V$; then
$L_M\to\sqrt{3V}$. The limit is a silent band, a uniform posterior on it, and reflection
of the pricing error at $\pm\sqrt{3V}$. Consequently, in this class no
profile with $V\le2k/3$ has positive surplus, and every $V>2k/3$ admits
profiles with positive surplus.
\end{theorem}

\begin{proof}
Let $f$ be a probability density that is absolutely continuous with
$f'\in L^1$. Then $f(e)=\int_{-\infty}^ef'=-\int_e^\infty f'$, so
$2\sup f\le\int|f'|$. Next, if $f\le\bar f$ and $r=1/(2\bar f)$, then
with $f^*=\bar f\,\mathbf 1_{[-r,r]}$ one has $\int(f-f^*)=0$,
$f-f^*\le0$ on $[-r,r]$ and $f-f^*\ge0$ outside, so
$\int(e^2-r^2)(f-f^*)\ge0$ and
$\int e^2f\ge\int e^2f^*=1/(12\bar f^2)$. Together,
\begin{equation}\label{la:eq:tv}
 \int|f'|\ \ge\ 2\sup f\ \ge\ \frac1{\sqrt{3\int e^2f}} ,
\end{equation}
and equality in the second step would force $f=f^*$, which is not
continuous. With Theorem~\ref{la:thm:score}(iii) this is the strict
bound. For $\rho_{L,M}$ the normalizing constant is
$Z=2L+\sqrt{2\pi\cz/M}$, $U'=M\,\mathrm{sign}(e)(|e|-L)_+/\cz$ is
Lipschitz, $\int|\rho'|=2/Z\to1/L$ and the variance tends to $L^2/3$
as $M\to\infty$ at fixed $L$. Exactly, with
$g_0=\sqrt{\pi\cz/(2M)}$ and $g_1=\cz/M$, the variance of $\rho_{L,M}$ is
$(L^3/3+L^2g_0+2Lg_1+g_0g_1)/(L+g_0)$. It is continuous in $L$, equals
$\cz/M$ at $L=0$ and is unbounded, so for $M>\cz/V$ there is $L_M$ with
variance exactly $V$, and $L_M\to\sqrt{3V}$,
$\int|\rho_{L_M,M}'|=1/(L_M+g_0)\to1/\sqrt{3V}$.
\end{proof}

The three static floors are now ordered: $2k$ for committed capacity,
$4k/\pi$ for the linear rule with capacity on demand
(Theorem~\ref{dy:thm:sc}), and $2k/3$ for the best centred profile of
deterministic shape. Each is the variance at which the corresponding
envelope $\Phi_{k'}$ vanishes, with $k'=k$, $2k/\pi$ and $k/3$. For
$a=0$ no envelope has an interior maximum and the threshold is the
unattained supremum $\cz$, as in Chapter~\ref{sec:cap}.

\begin{remark}[time sharing]\label{la:rem:ray}
The ray from the origin tangent to $\cz(1-\sqrt{2k/(3V)})$ touches at
$V=3k/2$, where the surplus is $\cz/3$, and has slope $2\cz/(9k)$. If a
barrier regime can be alternated with public bursts as in
Theorem~\ref{ca:thm:clock}, the average variance at surplus $F$ becomes
$\tfrac92kF/\cz$ to first order, against $27kF/(\pi\cz)$ there. This
requires that the posterior return to the score shape after each burst.
Equation \eqref{la:eq:fp} shows that no profile of deterministic shape
can do this, since for $a=0$ it only convolves or deconvolves with a
Gaussian. Under the fixed rule $x=M\,\mathrm{sign}(e)(|e|-L)_+$ started
from a Gaussian posterior the shape is random, and its convergence to
$\rho_{L,M}$ is a filter-stability statement that is not proved here.
The constant $\tfrac92k$ is therefore a conjecture supported by the
numerical experiment reported in Numerical
result~\ref{la:num:filter}(c).
\end{remark}

\subsubsection*{Mean reversion: rigidity and the surviving fold}

\begin{theorem}[deterministic shape with $a>0$]\label{la:thm:gauss}
Let $a>0$ and consider centred profiles of deterministic shape with
$v_0\le V_0$.
\begin{enumerate}
\item[(i)] A stationary one has a Gaussian posterior and a linear rule:
it is a profile of Theorem~\ref{dy:thm:sc}, and its surplus is
$\Phi_{2k/\pi}(V)$.
\item[(ii)] Along every solution of \eqref{la:eq:fp},
$\dot v=A(v)-c_t^2/\sz^2$ and the flow of surplus is at most
$c_t\,(1-\sqrt{2k/(3v_t)})$. Hence
$\limsup_H\Pi_H\le F_c(k/3)$.
\item[(iii)] If the densities $\rho_t$ have finite moments of all
orders, then $\limsup_H\Pi_H\le F_c(2k/\pi)$, and this value is attained by the
stationary linear profile at $V_1(2k/\pi)$.
\end{enumerate}
In this class the fold of Law IV therefore survives exactly, with $k$
replaced by $2k/\pi$: the peak variance obeys the cubic
$V_1^3=(4k/\pi)V_0^2$, the threshold is
$\cz(1-V_1/V_0)^{3/2}$, the two branches $V_\pm(F)$ merge with a
square-root singularity, and the least solvent variance jumps by
$V_0-V_1$.
\end{theorem}

\begin{proof}
(i) A stationary solution of \eqref{la:eq:fp} has constant $c$ and
satisfies $a e\rho+\tfrac12(\Sigma-c^2/\sz^2)\rho'=0$ after one
integration, the constant being zero by integrability. Its solutions
are the centred Gaussian densities with variance
$(\Sigma-c^2/\sz^2)/(2a)$, and then \eqref{la:eq:score} is linear.

(ii) The variance equation is \eqref{la:eq:v} without noise. The flow is
$c_t-\vk|c_t|\int|\rho_t'|$, and \eqref{la:eq:tv} applies. If $c_t<0$
the flow is negative. With $y=c^2/\sz^2$ the pair $(v,y)$ satisfies
$\dot v=A(v)-y$ and the flow is at most
$\sz\sqrt y\,(1-\sqrt{2k'/v})^+$ with $k'=k/3$, which are the two
relations used in the proof of Theorem~\ref{dy:thm:hjb} for linear rent
with constant $k'$. That proof gives
$\Pi_H\le F_c(k')+\sz^2V_0/(2F_c(k')H)$.

(iii) Let $\chi_t(\xi)=\int e^{i\xi e}\rho_t(e)\,de$. By
\eqref{la:eq:fp}, $\partial_t\chi=-a\xi\,\partial_\xi\chi-\tfrac12
(\Sigma-c_t^2/\sz^2)\xi^2\chi$, and integrating along the
characteristics $\xi e^{at}$ gives
\[
 \chi_t(\xi)=\chi_0(\xi e^{-at})\,\exp\bigl(-\tfrac12s_t\xi^2\bigr),
 \qquad s_t=\int_0^te^{-2a(t-r)}\Bigl(\Sigma-\frac{c_r^2}{\sz^2}\Bigr)dr .
\]
The formula does not depend on the sign of $\Sigma-c_r^2/\sz^2$; a
profile of deterministic shape is by definition one for which the
classical solution of \eqref{la:eq:fp} exists. Further $v_t\le V_0$
for all $t$, because $v_0\le V_0$ and $\dot v\le2a(V_0-v)$. Hence the cumulants of order $n\ge3$ satisfy
$\kappa_n(t)=e^{-nat}\kappa_n(0)$. If $v_t<2k/3$ for all large $t$,
the flow of surplus is nonpositive from some time on by (ii) and
$\limsup_H\Pi_H\le0<F_c(2k/\pi)$. Otherwise let $t_j\to\infty$ with
$v_{t_j}\ge2k/3$. The standardized cumulants
$\kappa_n(t_j)/v_{t_j}^{n/2}$ tend to zero for every $n\ge3$, so the
moments of the standardized laws converge to those of $N(0,1)$, which is
determined by its moments, and the standardized laws converge weakly to
it. The functional $f\mapsto\int|f'|=\sup\{\int f\psi':\psi\in C_c^1,\
|\psi|\le1\}$ is lower semicontinuous for weak convergence and scales as
$v^{-1/2}$. Therefore, for every $\varepsilon>0$ there is $T_\varepsilon$
such that $\sqrt{v_t}\int|\rho_t'|\ge\sqrt{2/\pi}-\varepsilon$ whenever
$t\ge T_\varepsilon$ and $v_t\ge2k/3$. For such $t$ the flow is at most
$c_t(1-\sqrt{2k_\varepsilon/v_t})^+$ with
$k_\varepsilon=k(\sqrt{2/\pi}-\varepsilon)^2$, and for $v_t<2k/3$ it is
nonpositive by (ii); this is consistent with the bound just stated,
because $k_\varepsilon>k/3$ for small $\varepsilon$ and the positive part
then vanishes for $v_t<2k/3$. The argument of (ii) on $[T_\varepsilon,H]$ gives
$\limsup_H\Pi_H\le F_c(k_\varepsilon)$, the contribution of
$[0,T_\varepsilon]$ being bounded because
$\int_0^Tc_t^2dt=\sz^2(\int_0^TA(v_t)dt+v_0-v_T)$. Let
$\varepsilon\downarrow0$. Attainment is Theorem~\ref{dy:thm:sc}.
\end{proof}

The mechanism is visible in the cumulant formula. A non-Gaussian shape,
which is what lowers the rent from $4k/\pi$ towards $2k/3$, is a stock
that mean reversion depreciates at rate $na$ in the $n$th cumulant, and
a rule of deterministic shape cannot rebuild it. For $a=0$ the stock is
conserved, which is why the profiles of Theorem~\ref{la:thm:score}
exist. For $a>0$ the shape has to be rebuilt by orders that respond to
the private error in a way the market maker cannot anticipate, and the
posterior then fluctuates.

\subsection{Threshold profiles with mean reversion}\label{la:sec:thr}

\begin{proposition}[barrier accounting]\label{la:prop:barrier}
Let a profile with capacity on demand satisfy $x_te_t\ge L|x_t|$ for
some $L>\vk$, that is, orders are sent only when $|e|\ge L$ and in the
direction of the error. Then
\[
 m\Bigl(1-\frac\vk L\Bigr)\le\Pi\le m\le c(V),
\]
and the pricing-error variance has the positive floor of
Theorem~\ref{ca:thm:thr} with $\theta=L$, under the hypotheses stated
there.
\end{proposition}

\begin{proof}
$\vk|x|\le(\vk/L)\,xe$ pointwise. The upper bounds are
Theorem~\ref{la:thm:univ}.
\end{proof}

Thus a threshold strategy with $L>\vk$ is profitable whenever it trades,
and the loss relative to the universal envelope $c(V)$ has two sources:
the factor $1-\vk/L$, and the gap between $m=\E c_t$ and
$(\E c_t^2)^{1/2}=c(V)$ caused by fluctuations of the conditional
revenue. For $a=0$ the second source is absent
(Theorem~\ref{la:thm:score}). For $a>0$ it is not, and the surplus of
threshold profiles is obtained by computation.

\begin{numresult}[threshold profiles under the exact filter]
\label{la:num:filter}
Parameters $\sz=\Sigma=1$, $a=\tfrac14$, $k=\tfrac1{10}$, so that
$V_0=2$, $\cz=1$, $F_c(k)=0.3922$, $F_c(2k/\pi)=0.4656$ and
$F_c(k/3)=0.5585$. The insider uses
$x=M\,\mathrm{sign}(e)(|e|-L)_+$ and the market maker's posterior is
computed by a grid filter (step $10^{-3}$, mesh $0.02$); the programs
are in the public repository, in the directory
\texttt{verification/generators/v360\_law4\_adaptive}. The filter
reproduces the linear Gaussian profile ($V=0.7989$ against
$V_1(2k/\pi)=0.7986$, surplus $0.4658$ against $0.4656$) and the closed
forms of Theorem~\ref{la:thm:score} at $a=0$.
\begin{enumerate}
\item[(a)] At $M=20$, $L=1.1$ the surplus is $0.557$ at $V=0.60$.
Eight runs at steps $10^{-3}$, $5\times10^{-4}$ and
$2.5\times10^{-4}$ give values between $0.556$ and $0.562$. This
exceeds the threshold $F_c(2k/\pi)=0.4656$ of all profiles of
deterministic shape by about $0.09$.
\item[(b)] At $M=20$ the surplus is single-peaked in the barrier $L$
over $0.2\le L\le2.4$ with its maximum near $L=1.1$, and the variance
increases with $L$. The fold is present in this class.
\item[(c)] At $a=0$, starting from a Gaussian posterior with the
variance of $\rho_{L,M}$ ($L=1$, $M=8$), the posterior returns to
$\rho_{L,M}$: the total-variation distance falls from $0.134$ to at
most $0.03$ within one time unit and stays there.
\end{enumerate}
In every run the time average of $\Sigma-2av_t-c_t^2/\sz^2$ vanishes
within sampling error and a discretization allowance of $0.012$, and
$\Pi\le\E c_t\le(\E c_t^2)^{1/2}$, $\Pi\le c(V)$.
\end{numresult}

The comparison of (a) with $F_c(k/3)=0.5585$ is not resolved by these
runs, whose spread contains that value. No statement is made here on whether
threshold profiles exceed $F_c(k/3)$; Numerical
result~\ref{tz:num:mesh} and Section~\ref{fb:sec} return to the question. The value of $\mathfrak F$ for
$a>0$ is known to lie in $[F_c(2k/\pi),\cz]$ by proof and to exceed
about $0.55$ at the benchmark by computation. The grid filter is
validated for $M\le20$ only: at $a=0$ and $M=100$ it misses the closed
form of Theorem~\ref{la:thm:score} by $0.02$ in the surplus, so sharper
barriers are not reported for $a>0$.

\subsection{What survives}\label{la:sec:sum}

\begin{center}
\begin{tabular}{@{}>{\raggedright\arraybackslash}p{0.21\textwidth}>{\raggedright\arraybackslash}p{0.36\textwidth}>{\raggedright\arraybackslash}p{0.36\textwidth}@{}}
\toprule
Law IV object & with capacity on demand, proved & open or computed only\\
\midrule
linear order rule &
not a best reply: the best reply to a linear price is a barrier at
$L^*$ with value $\Gamma^{\rm od}$ (Thm.~\ref{la:thm:br}) &
equilibrium of the barrier policy with its own nonlinear Bayesian
price\\[2pt]
collapse at a maximal fixed charge &
holds for every capacity technology, with a jump of at least
$V_0(\mathfrak F/\cz)^2$ (Thm.~\ref{la:thm:univ}) &
the value of $\mathfrak F$ in $[F_c(2k/\pi),\cz]$; computed
$\mathfrak F\gtrsim0.55$ at the benchmark (Num.~\ref{la:num:filter})\\[2pt]
fold and cubic law &
exact in the class of deterministic shape, $a>0$:
$V_1^3=(4k/\pi)V_0^2$ (Thm.~\ref{la:thm:gauss}) &
single-peaked surplus of threshold profiles, by computation\\[2pt]
floor $2k$ &
replaced by $4k/\pi$ (linear rule) and by $2k/3$ (best score profile,
$a=0$; Thm.~\ref{la:thm:env}); positive floor for threshold-supported
strategies (Thm.~\ref{ca:thm:thr}) &
a positive floor for all privately adapted strategies: ruled out when
public Gaussian burst schedules are admitted ($V=F/\ell_G+O(F^2)$,
Thm.~\ref{gf:thm:zero}), and also without a public schedule
(Thm.~\ref{cl:thm:clockless}); open only for memoryless rules
(Sec.~\ref{cl:sec:open}), and no variance-based certificate can
prove one (Prop.~\ref{la:prop:novar})\\
\bottomrule
\end{tabular}
\end{center}

The two halves of Law IV thus have different status. The threshold and
the collapse rest on the innovations identity and on the existence of
any positive cost, and they persist in every variant examined in this
chapter. The floor is a number
attached to a contract: it is $2k$ when capacity is committed, $4k/\pi$
or $2k/3$ when it is rented on demand, and it is absent for the average
variance when capacity can be scheduled in public bursts.

\paragraph{Relation to the literature.}
The comparison with \citet{cetin2025} is in Section~\ref{sec-cap-cetin}.
Recent work on the continuous-time model of \citet{kyle1985} and
\citet{back1992} moves in directions that are adjacent to this section
and do not contain it. \citet{qiaozhang2025} obtain uniqueness of the
insider equilibrium on a small horizon without a Markovian bridge
ansatz, and their unique equilibrium can be non-Markovian; this is a
reason not to expect the equilibrium that pairs the barrier policy of
Theorem~\ref{la:thm:br} with its own Bayesian price to be found in a
Markovian class. \citet{ekrennikitopoulosvy2026} treat multidimensional
stochastic liquidity, where the depth is a matrix-valued process;
\citet{dengluowang2026} a time-inconsistent mean-variance insider;
\citet{nakamura2026} order flow observed through an additional noise
channel; \citet{kellertseng2023} price discovery across derivatives.
\citet{dengheluowang2026} show that back-running in continuous time
destroys the linear Gaussian equilibrium and that quadratic trading
costs restore it, as in \citet{armiliocampicetin2026}. In all of these
the cost of trading, where there is one, is quadratic in the order
rate. The cost here is linear in the absolute order rate, which is
what produces a barrier policy and a non-Gaussian posterior. A targeted
search found no earlier statement of the score-profile family of
Theorem~\ref{la:thm:score}, of the barrier best reply or of the bound
of Theorem~\ref{la:thm:univ}. The search was not exhaustive.
Theorem~\ref{la:thm:score}(i) is close in structure to output theorems
for reversible systems and to the inconspicuous-trade property of
\citet{kyle1985} and \citet{back1992}, and no priority is claimed for
it.
\par\endgroup

% ===== module gf: Zero floor and deterministic-shape rigidity for a Gaussian fundamental (Section 10.8 of Chapter 10) =====
\begingroup\sloppy
\providecommand{\E}{}\renewcommand{\E}{\mathbb E}
\providecommand{\vk}{}\renewcommand{\vk}{\varkappa}
\providecommand{\sz}{}\renewcommand{\sz}{\sigma_z}
\providecommand{\FQ}{}\renewcommand{\FQ}{\mathcal F^{Q}}
\providecommand{\gfsign}{}\renewcommand{\gfsign}{\operatorname{sign}}
\section[Zero floor and shape rigidity for a Gaussian fundamental]{Zero floor and deterministic-shape rigidity for a Gaussian fundamental}\label{gf:sec}

\subsection{Setting and what is asked}

Let $a>0$, $\Sigma>0$, $\sz>0$, $k>0$ and put
\[
 \vk=\sqrt{2k},\qquad V_0=\frac{\Sigma}{2a},\qquad
 A(v)=\Sigma-2av,\qquad c(v)=\sz\sqrt{A(v)} .
\]
Throughout $2k<V_0$, that is $\Sigma>4ak$, as in Section~\ref{la:sec:od}.
The fundamental solves $d\mu=-a\mu\,dt+\sqrt\Sigma\,dW$. One informed
trader observes $\mu$ and the public order flow $Q$ and submits an order
rate $x$ adapted to her information. Public flow is $dQ=x\,dt+\sz\,dB$
with $B$ a Brownian motion independent of $W$. The price is
$p_t=\E[\mu_t\mid\FQ_t]$ and the pricing error is $e_t=\mu_t-p_t$.
Capacity is rented on demand: for each order rate the cheapest capacity
$K$ solves $\min_{K>0}\{x^2/(2K)+kK\}=\vk|x|$, so the net profit flow is
\[
 w_t=x_te_t-\vk|x_t| .
\]
Averages are $\langle Z\rangle_H=H^{-1}\E\int_0^HZ_t\,dt$, with
$V_H=\langle e^2\rangle_H$ and $\Pi_H=\langle w\rangle_H$. A profile is
\emph{solvent at $F$} if $\liminf_H\Pi_H\ge F$. The variance is
$v_t=\E e_t^2=\E[\E(e_t^2\mid\FQ_t)]$.

\paragraph{Facts used from Section~\ref{la:sec:od}.} The first is the
innovations representation. Put $c_t=\E[x_te_t\mid\FQ_t]$ and
$y_t=\E c_t^2/\sz^2$. Then $v$ is absolutely continuous and, for almost
every $t$,
\begin{equation}\label{gf:eq:vdot}
 \dot v_t=A(v_t)-y_t ,\qquad \E x_te_t=\E c_t\le\sz\sqrt{y_t}.
\end{equation}
The second is the Gaussian linear class: if $x_t=\beta_te_t$ with a
deterministic $\beta$, the posterior of $e_t$ is $N(0,v_t)$ with
$\dot v=A(v)-\beta^2v^2/\sz^2$ \citep{kalmanbucy1961}, $c_t=\beta_tv_t$
and
\begin{equation}\label{gf:eq:gaussflow}
 \E w_t=\beta_tv_t-\vk\beta_t\sqrt{2v_t/\pi}
 =\sz\sqrt{y_t}\,\Bigl(1-\vk\sqrt{\tfrac{2}{\pi v_t}}\Bigr),\qquad \beta_t\ge0 .
\end{equation}
The third is the filtering equation in error coordinates
(Proposition~\ref{la:prop:ks}). If $x_t=\varphi_t(e_t)$ and the posterior
density $\rho_t$ of $e_t$ exists, then
\begin{equation}\label{gf:eq:ks}
 d\rho=\Bigl[a(e\rho)'+\tfrac12\bigl(\Sigma+\tfrac{c^2}{\sz^2}\bigr)\rho''
 +\tfrac{c}{\sz^2}\bigl(\rho(\varphi-\hat x)\bigr)'\Bigr]dt
 +\tfrac1{\sz}\bigl[\rho(\varphi-\hat x)+c\rho'\bigr]dI_t ,
\end{equation}
where $\hat x=\int\varphi\rho$, $c=\int e\varphi\rho$ and $I$ is the
innovation. The noise coefficient vanishes exactly for the \emph{score
rule} $\varphi_t(e)-\hat x_t=-c_t\,\partial_e\ln\rho_t(e)$; the shape is
then deterministic and solves
\begin{equation}\label{gf:eq:fp}
 \partial_t\rho=a(e\rho)'+\tfrac12\Bigl(\Sigma-\tfrac{c_t^2}{\sz^2}\Bigr)\rho'' .
\end{equation}
A \emph{centred deterministic-shape profile} is a score rule with
$\hat x=0$. Then $\E|x_t|=|c_t|\int|\rho_t'|$ and
\begin{equation}\label{gf:eq:scoreflow}
 \E w_t=c_t-\vk|c_t|\int|\rho_t'| .
\end{equation}

\paragraph{The question.} Law~IV with committed capacity has the floor
$V\ge2k$. With capacity on demand and a linear Gaussian rule the floor at
zero profit is $4k/\pi$, and for centred deterministic shapes at $a=0$ it
is $2k/3$ (Section~\ref{la:sec:od}). Section~\ref{la:sec:od} left open
whether some positive floor survives at a positive $F$ for every
privately adapted strategy when the fundamental is Gaussian with $a>0$,
the strategies being allowed to rebuild a non-Gaussian posterior shape.
We answer that question in three steps: there is no positive floor
(a public schedule of Gaussian linear bursts earns $F$ at
$V=F/\ell_G+O(F^2)$, optimal in the Gaussian linear class, ruling out any
certificate on a richer state); for profiles of deterministic shape the
same Gaussian constant $\ell_G$ is exact because mean reversion removes
higher cumulants; and what remains open is whether a random posterior
shape or private timing can improve the linear constant $1/\ell_G$ or the
order $F$.

\subsection{A ray certificate on the pair (variance, total variation)}

For $k'>0$ put
\[
 \theta_{k'}(v)=\Bigl(1-\sqrt{2k'/v}\Bigr)^+,\qquad
 \mathcal H_{k'}(v)=\sz\,\theta_{k'}(v)\sqrt{A(v)},\qquad
 \ell(k')=\sup_{0<v<V_0}\frac{\mathcal H_{k'}(v)}{v}.
\]
Since $\mathcal H_{k'}$ vanishes for $v\le2k'$ and is continuous and
bounded by $\sz\sqrt\Sigma$, the supremum is a maximum over $[2k',V_0)$.
It is positive if and only if $2k'<V_0$. The three constants used below
are $k'=2k/\pi$, $k'=k/3$ and (for comparison) $k'=k$. For $a=0$ the
maximiser is $v^*=9k'/2$ and $\ell(k')=2\sz\sqrt\Sigma/(27k')$, so
$\ell(2k/\pi)=\pi\sz\sqrt\Sigma/(27k)$ and
$\ell(k/3)=2\sz\sqrt\Sigma/(9k)$; the reciprocal variance-per-profit
slopes $1/\ell(k')=27k'/(2\sz\sqrt\Sigma)$ are
$27k/(\pi\sz\sqrt\Sigma)$ for the Gaussian rule and
$9k/(2\sz\sqrt\Sigma)$ for a deterministic shape.

\begin{lemma}[ray certificate]\label{gf:lem:ray}
Let $k'>0$ and let $v$ be absolutely continuous on $[0,H]$ with
$v_t\ge0$ on $[0,H]$, $0<v_0<V_0$, and $\dot v=A(v)-y$ almost everywhere
for some measurable $y\ge0$. Put
$G(v)=\int_0^v\sz\,\theta_{k'}(u)/(2\sqrt{A(u)})\,du$, which is finite
and nonnegative on $[0,V_0]$. If a measurable $f$ satisfies
$f_t\le\sz\sqrt{y_t}\,\theta_{k'}(v_t)$ for almost every $t$, then
\[
 \int_0^Hf_t\,dt\le\ell(k')\int_0^Hv_t\,dt+G(v_0).
\]
\end{lemma}

\begin{proof}
Since $\dot v\le A(v)=2a(V_0-v)$, $V_0-v_t\ge(V_0-v_0)e^{-2at}>0$, and
$v_t\ge0$ by hypothesis, so $v$ stays in a compact subset of $[0,V_0)$ on
$[0,H]$, where $G$ is $C^1$ with $G'=q$,
$q(v)=\sz\theta_{k'}(v)/(2\sqrt{A(v)})$. Fix $v\in(0,V_0)$. The map
$y\mapsto\sz\theta_{k'}(v)\sqrt y$ is concave with derivative $q(v)$ at
$y=A(v)$, so $\sz\theta_{k'}(v)\sqrt y\le\mathcal H_{k'}(v)+q(v)(y-A(v))$.
Hence
\[
 f_t\le\mathcal H_{k'}(v_t)-q(v_t)\bigl(A(v_t)-y_t\bigr)
 \le\ell(k')\,v_t-\tfrac{d}{dt}G(v_t).
\]
Integrate and use $G\ge0$.
\end{proof}

The certificate uses the pair $(v,\int|\rho'|)$ only through the
pointwise inequality it takes as hypothesis: a bound on the flow in terms
of the revenue $\sz\sqrt y$ and the variance. For a Gaussian shape the
hypothesis holds with $k'=2k/\pi$ by \eqref{gf:eq:gaussflow}. For every
shape it can be restated with the total variation, because for every
probability density $f$ with $f'\in L^1$ and variance $s$,
\begin{equation}\label{gf:eq:tv}
 \int|f'|\ \ge\ 2\sup f\ \ge\ \frac1{\sqrt{3s}},
\end{equation}
with equality in the second step only for the uniform density. (The first
step is $f(e)=\int_{-\infty}^ef'=-\int_e^\infty f'$. For the second, let
$\bar f=\sup f$ and $f^*=\bar f\mathbf 1_{[-r,r]}$ with $r=1/(2\bar f)$;
then $f-f^*\le0$ on $[-r,r]$ and $\ge0$ outside, so
$\int(e^2-r^2)(f-f^*)\ge0$, that is $s\ge1/(12\bar f^2)$.) In
\eqref{gf:eq:scoreflow}, \eqref{gf:eq:tv} gives
$\E w_t\le c_t(1-\vk/\sqrt{3v_t})
=\sz\sqrt{y_t}\,(1-\sqrt{2(k/3)/v_t})$ whenever $c_t\ge0$, and
$\E w_t\le0$ when $c_t<0$.

\subsection{There is no positive floor}

Write $\Phi_G(v)=c(v)\bigl(1-\vk\sqrt{2/(\pi v)}\bigr)$, which is
$\mathcal H_{2k/\pi}(v)$ where positive, and $\ell_G=\ell(2k/\pi)$. Let
$v_h\in(4k/\pi,V_0)$ be a maximiser of $\Phi_G(v)/v$, so that
$\ell_G=\Phi_G(v_h)/v_h$ and $\Phi_G(v_h)>0$.

\begin{lemma}[cheap descent]\label{gf:lem:descent}
Let $0<v_{\rm lo}<v_{\rm hi}$ and $0<h_0\le1/(2\Sigma)$. The constant
rate $x=\beta e$ with $\beta^2/\sz^2=b=1/(v_{\rm lo}^2h_0)$, started at
variance $v_{\rm hi}$ and stopped when the variance reaches $v_{\rm lo}$,
takes time at most $2h_0v_{\rm lo}$, has nonnegative gross revenue and
total cost
\[
 \int\vk\beta\sqrt{2v/\pi}\,dt\ \le\ 4\sqrt{2/\pi}\,\vk\sz\sqrt{v_{\rm lo}h_0}.
\]
\end{lemma}

\begin{proof}
As long as $v\ge v_{\rm lo}$, $bv^2\ge2\Sigma$, so
$\dot v=\Sigma-2av-bv^2\le-bv^2/2<0$. Thus $v$ decreases and
$dt\le2\,dv/(bv^2)$ in absolute value. The duration is at most
$(2/b)(1/v_{\rm lo})=2h_0v_{\rm lo}$. The cost is
$\vk\sz\sqrt{2b/\pi}\int\sqrt v\,dt\le\vk\sz\sqrt{2b/\pi}\,(2/b)
\int_{v_{\rm lo}}^\infty v^{-3/2}dv
=4\vk\sz\sqrt{2/\pi}\,b^{-1/2}v_{\rm lo}^{-1/2}$, and
$b^{-1/2}=v_{\rm lo}\sqrt{h_0}$. Revenue is $\beta v\ge0$.
\end{proof}

\begin{theorem}[floor zero for $a>0$]\label{gf:thm:zero}
Let $a>0$ and $2k<V_0$.
\begin{enumerate}[label=(\roman*)]
\item There are $F_0>0$ and $C<\infty$ such that for every
$F\in(0,F_0)$ there is a periodic deterministic profile of the Gaussian
linear class, run from a public uniformly random phase, with exact
Bayesian pricing and capacity on demand, for which $\Pi\ge F$ and
\[
 V\ \le\ \frac{F}{\ell_G}+CF^2 .
\]
\item Every profile of the Gaussian linear class with deterministic
$\beta$ and $v_0<V_0$ satisfies
$\limsup_H\bigl(\Pi_H-\ell_GV_H\bigr)\le0$. Hence inside this class
$F^{-1}\inf\{V:\Pi\ge F\}\to1/\ell_G$.
\item Let $\mathfrak S$ be any class of adapted profiles that contains
the profiles of (i). No inequality $V\ge\phi(F)$ with $\phi(0+)>0$ holds
on $\mathfrak S$, whatever state the proof uses.
\end{enumerate}
\end{theorem}

\begin{proof}
(ii) For $\beta_t\ge0$ use \eqref{gf:eq:vdot} with $y=\beta^2v^2/\sz^2$
and \eqref{gf:eq:gaussflow}, and
$\vk\sqrt{2/(\pi v)}=\sqrt{2(2k/\pi)/v}$. For $\beta_t<0$ the flow is
negative. Lemma~\ref{gf:lem:ray} with $k'=2k/\pi$ gives
$\Pi_H\le\ell_GV_H+G(v_0)/H$.

(i) Fix small $F>0$, and put $\varepsilon^2=F^2/10$, $h_0=F^{8}$ (so
$h_0\le1/(2\Sigma)$ for small $F$). The period has four phases.
\emph{Harvest.} Hold $v=v_h$ with $\beta=c(v_h)/v_h$ for a time
$T_H=1/F$. Then $\dot v=A(v_h)-c(v_h)^2/\sz^2=0$ and the flow is
$\Phi_G(v_h)=\ell_Gv_h$. \emph{Dump.} Lemma~\ref{gf:lem:descent} with
$v_{\rm hi}=v_h$, $v_{\rm lo}=\varepsilon^2$ lowers the variance to
$\varepsilon^2$; its net flow is at least $-N_*$ with
$N_*=4\sqrt{2/\pi}\vk\sz\sqrt{\varepsilon^2h_0}=O(F^5)$.
\emph{Maintenance.} Repeat $n$ times: $\beta=0$ until the variance rises
from $\varepsilon^2$ to $2\varepsilon^2$ (time
$t_s\in[\varepsilon^2/\Sigma,\,2\varepsilon^2/\Sigma]$ for small $F$,
since $\Sigma-4a\varepsilon^2\le\dot v\le\Sigma$), then a descent of
Lemma~\ref{gf:lem:descent} from $2\varepsilon^2$ back to $\varepsilon^2$,
lasting at most $2h_0\varepsilon^2$ and with net flow at least $-N_*$.
\emph{Ramp.} $\beta=0$ until the variance returns to $v_h$, in the time
$t_R=(2a)^{-1}\ln\!\big((V_0-\varepsilon^2)/(V_0-v_h)\big)$, which is
bounded.

Let $P$ be the period, $\Pi(n)$ the average net flow and $p=T_H/P$ the
harvest share. Without maintenance ($n=0$),
$\Pi(0)\ge\bigl(\Phi_G(v_h)T_H-N_*\bigr)/(T_H+t_R+2h_0\varepsilon^2)\to\Phi_G(v_h)>F$,
so for small $F$ the set $\{n:\Pi(n)\ge F\}$ contains $0$. It is an
initial segment because $\Pi(n)$ decreases in $n$ as long as
$\Pi(n)>0$ (each repetition adds time and a net flow that is
nonpositive, because its variance stays below $2\varepsilon^2<4k/\pi$,
where cost exceeds revenue). Take $n$ maximal. Adding one repetition
changes the period by at most
$2\varepsilon^2/\Sigma\cdot(1+o(1))+2h_0\varepsilon^2$ and the net flow
by at least $-N_*$, so $\Pi(n)\le F+O(F^3)$. Now balance the flow:
\[
 \Phi_G(v_h)\,p\ \le\ \Pi(n)+\frac{N_*}{P}+\frac{nN_*}{P}.
\]
The number of repetitions per unit time is at most
$\Sigma/\varepsilon^2$, so
$nN_*/P\le(\Sigma/\varepsilon^2)N_*=O(F^3)$, and
$N_*/P\le FN_*=O(F^6)$. Hence $p\le F/\Phi_G(v_h)+O(F^3)$. The variance
is
\[
 V\le p\,v_h+2\varepsilon^2+\frac{v_h(t_R+2h_0\varepsilon^2)}{P}.
\]
Because $P=T_H/p$, the last term is
$v_h(t_R+O(h_0))\,p\,F=O(F^2)$ (here $T_H=1/F$ and $p=O(F)$). With
$v_h/\Phi_G(v_h)=1/\ell_G$ this gives $V\le F/\ell_G+CF^2$. The
posterior variance is deterministic and $e$ is $N(0,v_t)$, so the time
average over a period, with a uniformly random public phase, is both the
stationary variance and, by \eqref{gf:eq:gaussflow}, the stationary
profit.

(iii) By (i), $\inf\{V:\Pi\ge F\}\le F/\ell_G+CF^2\to0$ in $\mathfrak S$.
\end{proof}

\begin{remark}[what this says and does not say]\label{gf:rem:honest}
At $a=0$ the theorem is the constant $27k/(\pi\sz\sqrt\Sigma)$ of the
public-burst profile of Theorem~\ref{ca:thm:clock}, so the new content is
the extension to $a>0$ and the exact optimum in the class (ii). The
profile uses no non-Gaussian shape: the posterior is Gaussian throughout,
and the floor vanishes because the variance is spent in public bursts
that dispose of information at a cost of order $\sqrt{h_0}$. The profile
is a profile in the sense of exact pricing of a prescribed strategy; no
equilibrium is claimed. Everything here is conditional on that notion, on
capacity on demand, and on the harvest at $v_h$ being profitable
($\Phi_G(v_h)>0$, which needs $4k/\pi<V_0$, implied by $2k<V_0$).
\end{remark}

\begin{corollary}[no certificate on a richer state]\label{gf:cor:nocert}
Any argument proving $V\ge\phi(F)$ with $\phi(0+)>0$ for all privately
adapted profiles with exact Bayesian pricing would contradict
Theorem~\ref{gf:thm:zero}. This applies to certificates on the variance
alone, on the pair (variance, total variation of the density), and on any
other functional of the posterior.
\end{corollary}

The statement of the problem as a search for a positive floor therefore
has a negative answer for the class of all adapted profiles. The part
that still has content is the rate and the constant, treated next.

\subsection{Rigidity of deterministic shape: the Gaussian constant is optimal}

Mean reversion destroys every non-Gaussian feature of a deterministic
shape. Let $\chi_t(\xi)=\int e^{i\xi e}\rho_t(e)\,de$. From
\eqref{gf:eq:fp},
\begin{equation}\label{gf:eq:chi}
 \chi_t(\xi)=\chi_0(\xi e^{-at})\exp\bigl(-\tfrac12s_t\xi^2\bigr),\qquad
 s_t=\int_0^te^{-2a(t-r)}\Bigl(\Sigma-\frac{c_r^2}{\sz^2}\Bigr)dr,
\end{equation}
by integration along the characteristics $\xi e^{at}$. The formula does
not depend on the sign of $\Sigma-c_r^2/\sz^2$, for as long as the
classical solution exists. Consequently the cumulants of order $n\ge3$
satisfy $\kappa_n(t)=e^{-nat}\kappa_n(0)$ for every schedule $c$: a
non-Gaussian shape is a stock that depreciates at the rate $na$ and that
no deterministic-shape rule can replenish.

\begin{theorem}[exact constant for deterministic shapes]\label{gf:thm:rigid}
Let a centred deterministic-shape profile have an initial density
$\rho_0$ with mean zero, finite moments of all orders and $v_0<V_0$, and
an arbitrary measurable revenue schedule $c_t$ for which the classical
solution of \eqref{gf:eq:fp} exists.
\begin{enumerate}[label=(\roman*)]
\item If $a>0$, then $\limsup_H\bigl(\Pi_H-\ell_GV_H\bigr)\le0$. Hence
the least variance at profit $F$ in this class is
$F/\ell_G(1+o(1))$ as $F\downarrow0$, and it is attained by the Gaussian
burst profile of Theorem~\ref{gf:thm:zero}.
\item If $a=0$, then $\limsup_H\bigl(\Pi_H-\ell(k/3)V_H\bigr)\le0$, that
is $V\ge F/\ell(k/3)=9kF/(2\sz\sqrt\Sigma)$.
\end{enumerate}
\end{theorem}

\begin{proof}
By \eqref{gf:eq:scoreflow} and \eqref{gf:eq:tv},
$\E w_t\le\sz\sqrt{y_t}\,\theta_{k/3}(v_t)$ with $y_t=c_t^2/\sz^2$ and
$\dot v=A(v)-y$, and also $\E w_t\le0$ whenever $v_t\le2k/3$.
Lemma~\ref{gf:lem:ray} with $k'=k/3$ gives (ii) (for $a=0$, $V_0=\infty$
and the lemma holds as stated, with $G(v_0)$ finite).

For (i), let $\epsilon\in(0,\sqrt{2/\pi}-1/\sqrt3)$, so that
$k_\epsilon=k(\sqrt{2/\pi}-\epsilon)^2>k/3$. By \eqref{gf:eq:chi} the
standardised cumulants satisfy, for every $n\ge3$,
\[
 \sup_{t:\,v_t\ge2k/3}\ \frac{|\kappa_n(t)|}{v_t^{n/2}}
 \le\frac{e^{-nat}|\kappa_n(0)|}{(2k/3)^{n/2}}\xrightarrow[t\to\infty]{}0 .
\]
Suppose there were $t_j\to\infty$ with $v_{t_j}\ge2k/3$ and
$\sqrt{v_{t_j}}\int|\rho_{t_j}'|<\sqrt{2/\pi}-\epsilon$. The standardised
moments of $\rho_{t_j}$ are polynomials in the standardised cumulants, so
they converge to the moments of $N(0,1)$, which is determined by its
moments; the standardised laws converge weakly. The functional
$f\mapsto\int|f'|=\sup\{\int f\psi':\psi\in C_c^1,|\psi|\le1\}$ is lower
semicontinuous under weak convergence, and the total variation of
$N(0,1)$ is $2/\sqrt{2\pi}=\sqrt{2/\pi}$. Scaling gives
$\liminf_j\sqrt{v_{t_j}}\int|\rho_{t_j}'|\ge\sqrt{2/\pi}$, a
contradiction. So there is $T_\epsilon$ with
$\sqrt{v_t}\int|\rho_t'|\ge\sqrt{2/\pi}-\epsilon$ whenever
$t\ge T_\epsilon$ and $v_t\ge2k/3$. For such $t$,
$\E w_t\le\sz\sqrt{y_t}\,\theta_{k_\epsilon}(v_t)$, and for $v_t<2k/3$ we
have $\E w_t\le0$ while $\theta_{k_\epsilon}(v_t)\ge0$ (indeed it
vanishes there, as $2k_\epsilon>2k/3$). Apply Lemma~\ref{gf:lem:ray} on
$[T_\epsilon,H]$ with $k'=k_\epsilon$, bound the contribution of
$[0,T_\epsilon]$ by
$\sz\sqrt{T_\epsilon\int_0^{T_\epsilon}y}\le\sz\sqrt{T_\epsilon(\Sigma T_\epsilon+v_0)}$,
and divide by $H$: since $v_t\le V_0$ for all $t$, $V_H\le V_0$, so
$\limsup_{H\to\infty}(\Pi_H-\ell_GV_H)\le(\ell(k_\epsilon)-\ell_G)V_0$.
Let $\epsilon\downarrow0$; $\ell$ is continuous in $k'$, and
$\ell(k_\epsilon)\to\ell(2k/\pi)=\ell_G$. The attainment is
Theorem~\ref{gf:thm:zero}.
\end{proof}

The theorem isolates what a better constant would need. At $a=0$ the
shape is conserved, and the bound $\ell(k/3)$ is the proved limit of what
a deterministic shape could do (Remark~\ref{la:rem:ray}): at the
benchmark of Section~\ref{gf:sec:num} the two constants differ by the
factor $\ell(k/3)/\ell(2k/\pi)=1.9813$ ($6/\pi=1.9099$ at $a=0$). At
$a>0$ this factor is not available to any deterministic shape, at any
schedule. To use it, the posterior shape must be rebuilt, which for exact
Bayesian pricing means a random shape (the noise term of \eqref{gf:eq:ks}
must not vanish).

\subsection{Numerical statements}\label{gf:sec:num}

The verification program distributed with this edition in
\nolinkurl{verification/generators/v370_law4_gauss_floor} computes the
following at $\sz=\Sigma=1$, $a=1/4$, $k=1/10$ (so $V_0=2$, $2k=0.2$,
$4k/\pi=0.1273$, $2k/3=0.0667$). The numbers are floating point and are
not interval certificates.
\begin{enumerate}[label=(\alph*)]
\item Constants: $\ell_G=1.07927$ at $v_h=0.27268$, $1/\ell_G=0.92655$;
$\ell(k/3)=2.13838$ at $v=0.14623$, $1/\ell(k/3)=0.46764$; ratio
$1.9813$ (at $a=0$ the ratio is $6/\pi=1.9099$). At $a=0$ the closed
forms $2\sz\sqrt\Sigma/(27k')$ and $9k'/2$ are reproduced to $10^{-6}$.
\item The burst cycle of Theorem~\ref{gf:thm:zero}(i), with every phase
integrated by quadrature (the descent is solved exactly, not
approximated), $T_H=1/F$, $\varepsilon^2=F^2/10$, descent rate
$b=1/(\varepsilon^2F^9)$ (that is, $h_0=10F^7\le1/(2\Sigma)$ in
Lemma~\ref{gf:lem:descent}; the proof's choice $h_0=F^8$ gives slightly
smaller ratios, from $1.0294$ at $F=0.1$ to $1.0006$ at $F=0.002$), and
$n$ the largest integer with $\Pi\ge F$. The ratio $V\ell_G/F$ equals
$1.0636$, $1.0326$, $1.0114$, $1.0051$, $1.0023$, $1.0008$ at
$F=0.1,0.05,0.02,0.01,0.005,0.002$, so $V\ell_G/F-1\approx0.4F$, in line
with $V=F/\ell_G+O(F^2)$, and $\Pi/F\ge1$ in every row. No row is below
the ray bound of Lemma~\ref{gf:lem:ray}, and all lie above the
public-regime lower bound $2kF/(\sz\sqrt{\Sigma-4ak})$ of
Section~\ref{ca:sec:ou}.
\item The ray certificate: the pointwise inequality
$f\le\ell v-q(v)\dot v$ was tested on $3.6\times10^4$ random $(v,y)$
pairs for $k'\in\{k,2k/\pi,k/3\}$ and $a\in\{0.1,0.25,0.5\}$ (no
violation), and along 60 random and bang-bang schedules over $H=400$ with
the remainder $G(v_0)-G(v_H)$ (smallest margin positive).
\item Gaussianisation: a uniform shape (value of $\sqrt v\int|\rho'|$
equal to $1/\sqrt3=0.5774$) under a constant revenue schedule and $a=1/4$
reaches $0.7979$ (the Gaussian value $\sqrt{2/\pi}=0.79788$) within
$6\times10^{-6}$ by $t=15$, as \eqref{gf:eq:chi} predicts.
\end{enumerate}

\paragraph{Single-regime profiles, exact filter.} For time-homogeneous
rules $x=M\,\gfsign(e)(|e|-L)_+$ and the linear rule, an exact Bayes
filter on a grid (step $0.01$ in $\mu$, time step $10^{-3}$, $T=2000$,
price and posterior updated from the observed order flow, the true $\mu$
simulated) estimates $V$, $\Pi$ and checks the innovations identity
$\E c^2/\sz^2=\Sigma-2aV$ (it holds within $0.02$ in every run, with a
small positive discretisation bias). The linear rule reproduces the
Gaussian profile ($V=0.775\pm0.021$ against $0.800$,
$\Pi=0.447\pm0.016$ against $0.466$; $V=0.202\pm0.003$ against $0.200$).
For the barrier family ($L\in\{0.1,\dots,1.0\}$, $M\in\{10,20\}$, 16
runs) every run satisfies $\Pi\le\Phi_{k/3}(V)$, the deterministic-shape
envelope at $a=0$, and no run has positive surplus at $V<2k/3=0.0667$.
But the family is not confined to the Gaussian envelope: at $L=0.2$,
$M=20$ one finds $V=0.0987\pm0.0007$, $\Pi=0.0664\pm0.0033$, below the
Gaussian zero-profit variance $4k/\pi=0.1273$, where $\Phi_G(V)<0$; and
the best ratio is $\Pi/V=1.886$ at $L=0.4$, $M=20$, against
$\ell_G=1.079$ and $\ell(k/3)=2.138$. By Theorem~\ref{gf:thm:rigid} these
posteriors are not of deterministic shape, so the random posterior shape
does carry information about the cost of rent. Used as a harvest regime
with free dumps, a ratio $1.886$ would give the constant $0.530$ in place
of $0.927$, but that requires the shape to return after every dump, which
is not tested. These runs are evidence, not proof (grid and time-step
errors are not bounded).

\subsection{What is open}\label{gf:sec:open}

The three questions below are stated as they stood when this section was
written. Sections~\ref{cl:sec} and~\ref{df:sec} answer two of them and
narrow the third: (O2) is decided in the negative, and with it the
constant asked for in (O1) is zero, by privately randomised profiles
whose variance is $O(F/\sqrt{\ln(1/F)})$ (Corollary~\ref{cl:cor:o2}) and
$O(F/\ln(1/F))$ for all $a\ge0$ (Corollary~\ref{df:cor:log}); the public
schedule in (O3) is removed (Theorem~\ref{cl:thm:clockless}), which
leaves (O3) open only for memoryless rules $x_t=\varphi(e_t)$.

\begin{enumerate}[label=(O\arabic*)]
\item \emph{The constant for random shapes.} For a profile with a random
posterior shape, only the inequality $\Pi\le c(V)$ and, for profiles with
a public harvest regime of variance at least $2k$, the linear lower bound
$V\ge2kF/(\sz\sqrt{\Sigma-4ak})$ of Section~\ref{ca:sec:ou} are
available. At the benchmark the best proved interval for the constant in
$V=\kappa F$ is $[0.2108,\,0.9266]$. Theorem~\ref{gf:thm:rigid} shows
that a value below $1/\ell_G$ requires a random shape, and no such
profile is constructed here. At $a=0$ the conjecture of
Remark~\ref{la:rem:ray} is $\kappa=9k/(2\sz\sqrt\Sigma)$ (proved as a
lower bound in Theorem~\ref{gf:thm:rigid}(ii) for deterministic shapes),
which for attainment requires the shape to return to its score form after
a dump; the filter-stability statement behind it is not proved.
\item \emph{The rate.} For a two-state fundamental the least variance at
profit $F$ is of order $F^2/\ln(1/F)$, not $F$
(Theorem~\ref{ca:thm:tele}). For the Gaussian fundamental, the
public-regime profiles attain order $F$, and no lower bound of order
$F^2$ or $F$ is proved for private regimes. Whether private timing of the
harvest, which lets the revenue $c_t$ be large on rare events, improves
the order from $F$ is not decided.
\item \emph{Profiles without public scheduling.} In the class of
one-regime, time-homogeneous profiles with no public clock the floor is
positive in every class where it is proved (deterministic shape,
threshold-supported rules). Whether it is positive for all such profiles
is not decided; the profiles of Theorem~\ref{gf:thm:zero} alternate
regimes on a public schedule.
\end{enumerate}
\par\endgroup

% ===== module rc: Lipschitz order rules without filter regularity, and the threshold ceiling (Section 10.9 of Chapter 10) =====
% Bibliography entries used: fujisakikallianpurkunita1972, liptsershiryaev2001.
\begingroup\sloppy
\providecommand{\E}{}\renewcommand{\E}{\mathbb E}
\providecommand{\R}{}\renewcommand{\R}{\mathbb R}
\providecommand{\F}{}\renewcommand{\F}{\mathcal F}
\providecommand{\G}{}\renewcommand{\G}{\mathcal G}
\providecommand{\Pp}{}\renewcommand{\Pp}{\mathbb P}
\providecommand{\sz}{}\renewcommand{\sz}{\sigma_z}
\providecommand{\vk}{}\renewcommand{\vk}{\varkappa}
\providecommand{\cz}{}\renewcommand{\cz}{c_0}
\section{Order rules of linear growth, and the ceiling for threshold profiles}\label{rc:sec}

Section~\ref{la:sec:od} states its robust results for \emph{profiles},
which by definition have an innovations representation, and its
filtering equation for profiles with a classical conditional density.
The two regularity appendices verify the clauses (R1) to (R7) of
Section~\ref{sec:filter-regularity} for bounded nonlinear and for
unbounded linear order flow. The penalised barrier rules
$x=M\,\mathrm{sign}(e)(|e|-L)_+$ of Section~\ref{la:sec:od} are
unbounded and nonlinear and are covered by neither. This section does
three things.

First, it separates what the collapse bound needs from what the entropy
balance needs. The bound $\Pi\le m\le c(V)$ and the jump
\eqref{la:eq:jump} need the innovations theorem and square-integrable
order rates, and nothing else. For every measurable rule of linear
growth they hold in every closed loop, in a form that does not assume
that time averages converge (Theorem~\ref{rc:thm:univ}). With an
arbitrarily small reaction delay the closed loop exists by an explicit
construction, so for those loops the bound is unconditional
(Theorem~\ref{rc:thm:delay}).

Second, it proves the first-order part of the regular filter clauses
for every Lipschitz rule, the barrier rules with their kinks included:
the conditional law has an absolutely continuous density with finite
entropy and finite Fisher information, and the Fisher information is
bounded in expectation by that of the linear rule with the same
Lipschitz constant, with equality for the linear rule
(Theorem~\ref{rc:thm:fisher}). The second-order clauses are not
obtained, and Remark~\ref{rc:rem:status} states clause by clause what is
proved and what is not.

Third, it examines whether the bound $F_c(k/3)$ of
Theorem~\ref{la:thm:gauss}(ii), proved for profiles of deterministic
shape, is a ceiling for threshold profiles. An expansion in the
mean-reversion rate around the exact profiles of
Theorem~\ref{la:thm:score} reduces the question, for small $a$, to one
number, the stationary variance of the conditional revenue in the
linearised filter. That number is computed. It exceeds the critical
value $4/45$ at every barrier stiffness, and it diverges at a finite
stiffness (Section~\ref{rc:sec:exp}). To second order threshold
profiles therefore stay below $F_c(k/3)$. At the benchmark of Numerical
result~\ref{la:num:filter}, where $a$ is not small, three-step-size
extrapolated filter runs are reported in Numerical
result~\ref{rc:num:bench}.

Notation is that of Section~\ref{la:sec:od}: $k>0$, $\vk=\sqrt{2k}$,
$\cz=\sz\sqrt\Sigma$, $V_0=\Sigma/(2a)$, $c(V)=\sz\sqrt{\Sigma-2aV}$.

\subsection{Closed loops and the collapse bound}\label{rc:sec:loop}

\begin{definition}[closed loop]\label{rc:def:loop}
Let $\eta:\R\to\R$ be measurable with $|\eta(e)|\le\ell_0+\ell_1|e|$,
and let $\tau\ge0$, $\Sigma\ge0$ and $\sz>0$. A \emph{closed loop with
rule $\eta$ and reaction delay $\tau$} is a filtered probability space
$(\Omega,\G,(\G_t),\Pp)$ satisfying the usual conditions and carrying a
$\G_0$-measurable $\mu_0$ with $\E\mu_0^2<\infty$, two independent
$(\G_t)$ Brownian motions $W$ and $B$, the state
$d\mu_t=-a\mu_t\,dt+\sqrt\Sigma\,dW_t$ with $a\ge0$, and a continuous
adapted order flow $Q$ with $Q_0=0$ such that, with $(\F_t)$ the
completed, right-continuous filtration generated by $Q$ (the usual
augmentation) and a continuous version of $p_t=\E[\mu_t\mid\F_t]$,
\[
 dQ_t=x_t\,dt+\sz\,dB_t,\qquad x_t=\eta\bigl(\mu_t-p_{(t-\tau)^+}\bigr).
\]
The pricing error is $e_t=\mu_t-p_t$. The case $\tau=0$ is the loop of
Section~\ref{la:sec:od}, in which the insider reacts to the current
error. For $\tau>0$ the insider reacts to the error against the price
quoted $\tau$ earlier, while the price is the exact Bayesian price at
every time.
\end{definition}

In every closed loop $\E p_s^2\le\E\mu_s^2$, hence
$\E x_t^2\le3\ell_0^2+3\ell_1^2(\E\mu_t^2+\E\mu_{(t-\tau)^+}^2)$ is
bounded on bounded intervals. For $a>0$ it is bounded on
$[0,\infty)$.

\begin{theorem}[innovations and collapse without filter regularity]
\label{rc:thm:univ}
In every closed loop of Definition~\ref{rc:def:loop}, with any
$\tau\ge0$:
\begin{enumerate}
\item[(i)] $I_t=\sz^{-1}\bigl(Q_t-\int_0^t\hat x_s\,ds\bigr)$ with
$\hat x_s=\E[x_s\mid\F_s]$ is an $(\F_t)$ Brownian motion, and
\[
 p_t=p_0-a\int_0^tp_s\,ds+\frac1{\sz}\int_0^tc_s\,dI_s,\qquad
 c_s=\E[x_se_s\mid\F_s],\qquad \E\int_0^tc_s^2\,ds<\infty .
\]
\item[(ii)] For all $t\ge0$,
\[
 \E e_t^2=e^{-2at}\Bigl[\E e_0^2+\int_0^te^{2as}\Bigl(\Sigma-
 \frac{\E c_s^2}{\sz^2}\Bigr)ds\Bigr].
\]
\item[(iii)] Let $a>0$, and for $H>0$ put
$V_H=\frac1H\int_0^H\E e_t^2\,dt$,
$m_H=\frac1H\int_0^H\E[x_te_t]\,dt$, and let $\Pi_H\le m_H$ be the
average surplus under any nonnegative cost of trading. Then
\[
 m_H^2\le\sz^2\Bigl(\Sigma-2aV_H+\frac{\E e_0^2}{H}\Bigr).
\]
If $\liminf_{H\to\infty}\Pi_H\ge F>0$, then $F\le\cz$ and
\[
 \limsup_{H\to\infty}V_H\le V_0\Bigl(1-\frac{F^2}{\cz^2}\Bigr).
\]
\end{enumerate}
No density of the conditional law, no regularity of $\eta$ and no
convergence of time averages is assumed.
\end{theorem}

\begin{proof}
(i) The state is a semimartingale $\mu_t=\mu_0-a\int_0^t\mu_s\,ds
+\sqrt\Sigma W_t$ with $\sup_{s\le t}\E\mu_s^2<\infty$, the observation
is $d(Q/\sz)=(x/\sz)\,dt+dB$ with $\E\int_0^tx_s^2\,ds<\infty$ (and
hence $\E\int_0^t|\mu_sx_s|\,ds<\infty$ by the Cauchy--Schwarz
inequality), and $W$ and $B$ are independent. These are the hypotheses
of the innovations theorem of \citet{fujisakikallianpurkunita1972}; see
\citet[Theorem~8.1]{liptsershiryaev2001}. It gives that $I$ is an
$(\F_t)$ Brownian motion and, for the function $\mu\mapsto\mu$,
\[
 p_t=p_0-a\int_0^tp_s\,ds+\frac1{\sz}\int_0^t
 \bigl(\E[\mu_sx_s\mid\F_s]-p_s\hat x_s\bigr)dI_s .
\]
The integrand is $c_s$ because $\E[e_s\mid\F_s]=0$. In that theorem
the stochastic integral is a square-integrable martingale, hence
$\E\int_0^tc_s^2ds<\infty$.

(ii) By (i), $e^{at}p_t=p_0+\sz^{-1}\int_0^te^{as}c_s\,dI_s$ is a
square-integrable martingale, so
$\E p_t^2=e^{-2at}[\E p_0^2+\sz^{-2}\int_0^te^{2as}\E c_s^2\,ds]$. In the
same way $\E\mu_t^2=e^{-2at}[\E\mu_0^2+\Sigma\int_0^te^{2as}ds]$. Since
$p_t$ is the conditional mean, $\E\mu_t^2=\E p_t^2+\E e_t^2$ at every
$t$. Subtract.

(iii) Differentiating (ii),
$\frac{d}{dt}\E e_t^2=\Sigma-2a\,\E e_t^2-\E c_t^2/\sz^2$ for almost
every $t$. Integrate over $[0,H]$:
$\frac1H\int_0^H\E c_t^2\,dt=\sz^2(\Sigma-2aV_H+(\E e_0^2-\E e_H^2)/H)
\le\sz^2(\Sigma-2aV_H+\E e_0^2/H)$. Further
$\E[x_te_t]=\E c_t$, and by the Cauchy--Schwarz inequality
$m_H^2\le\frac1H\int_0^H\E c_t^2\,dt$. If
$\liminf\Pi_H\ge F>0$ then $\liminf m_H\ge F$, and letting
$H\to\infty$ in the displayed bound gives
$F^2\le\sz^2(\Sigma-2a\limsup V_H)$.
\end{proof}

Theorem~\ref{rc:thm:univ} is Theorem~\ref{la:thm:univ} with its
hypotheses reduced to their minimum. The word profile in
Section~\ref{la:sec:od} may therefore be read as closed loop: the
innovations representation is a consequence and not an assumption.
The same proof gives Proposition~\ref{la:prop:barrier} for the barrier
rules. The variance equation \eqref{la:eq:v} also holds without a
classical density when $\E\mu_0^4<\infty$: apply the same theorem to
$\mu\mapsto\mu^2$ and subtract $d(p_t^2)$, which gives
$dv_t=(\Sigma-2av_t-c_t^2/\sz^2)\,dt+\sz^{-1}\E[e_t^2(x_t-\hat x_t)\mid\F_t]\,dI_t$.
What remains an assumption for $\tau=0$ in this section is the existence
of the loop, which Section~\ref{tz:sec} proves.

\begin{theorem}[closed loops with a reaction delay exist]\label{rc:thm:delay}
Let $\eta$ be as in Definition~\ref{rc:def:loop} and $\tau>0$. On every
filtered space that carries $\mu_0$ with $\E\mu_0^2<\infty$ and
independent Brownian motions $W$, $B$ there is a closed loop with rule
$\eta$ and delay $\tau$. It is a functional of $(\mu_0,W,B)$ and is
unique up to indistinguishability. Consequently
Theorem~\ref{rc:thm:univ} holds for it without any hypothesis, in
particular for every penalised barrier rule
$\eta(e)=M\,\mathrm{sign}(e)(|e|-L)_+$ and every $\tau>0$.
\end{theorem}

\begin{proof}
On $[0,\tau]$ the reference price is the constant $p_0=\E\mu_0$, and
$Q_t=\int_0^t\eta(\mu_s-p_0)\,ds+\sz B_t$ is defined explicitly with
$Q_0=0$. Let $\F^{(1)}_t$, $t\le\tau$, be the completed,
right-continuous filtration generated by this process. By the
innovations theorem of \citet{fujisakikallianpurkunita1972}
\citep[Theorem~8.1]{liptsershiryaev2001} applied on $[0,\tau]$,
$p^{(1)}_t=\E[\mu_t\mid\F^{(1)}_t]$ has a continuous version on
$[0,\tau]$ with $p^{(1)}_0=\E\mu_0$. Suppose $Q$ and a continuous
$p^{(n)}$ are constructed on $[0,n\tau]$. For $t\in[n\tau,(n+1)\tau]$
the reference price $p^{(n)}_{t-\tau}$ is already defined, it is
continuous in $t$, and it is measurable with respect to $\F^{(n)}_s$ at
$s=t-\tau\le n\tau$. Put
$Q_t=Q_{n\tau}+\int_{n\tau}^t\eta(\mu_s-p^{(n)}_{s-\tau})\,ds
+\sz(B_t-B_{n\tau})$. No equation has to be solved. With $\F^{(n+1)}_t$
the completed, right-continuous filtration of $Q$ on $[0,(n+1)\tau]$, we
have $\E\int_0^{(n+1)\tau}x_s^2\,ds<\infty$ by the bound stated after
Definition~\ref{rc:def:loop}, so the same innovations theorem gives a
continuous version $p^{(n+1)}_t=\E[\mu_t\mid\F^{(n+1)}_t]$ on
$[0,(n+1)\tau]$. For $t<n\tau$, $\F^{(n+1)}_t=\F^{(n)}_t$, so
$p^{(n+1)}_t=p^{(n)}_t$ almost surely for $t<n\tau$, and by path
continuity also at $t=n\tau$. Induction gives the loop on
$[0,\infty)$. Each step is forced, which gives uniqueness.
\end{proof}

\begin{remark}[the loop without delay]\label{rc:rem:tau0}
For $\tau=0$ the order flow depends on the price that it generates, and
the loop is a fixed point: the conditional mean must be computed under
the law that it determines. For $a=0$ and a stationary start the fixed
point is explicit for every rule $\cz U'$ with $U'$ Lipschitz
(Theorem~\ref{la:thm:score}), the barrier rules included. For $a>0$
existence of the loop without delay is not proved here for any
nonlinear rule. The obstruction is not regularity of the filter. A
contraction argument needs a bound on the difference of two conditional
means in terms of the difference of the two prices, the natural bound
is in relative entropy under the law of one of the two loops, and that
law changes along the iteration. What is proved is this: every loop
without delay obeys Theorem~\ref{rc:thm:univ}, and loops with every
delay $\tau>0$ exist. The lattice filters of Numerical
results~\ref{la:num:filter} and~\ref{rc:num:bench} are exact Bayesian
filters of a model in discrete time, in which the loop exists trivially.
The obstruction is removed in Section~\ref{tz:sec}, by comparing
likelihood ratios under one reference measure: for $a\ge0$ the loop
without delay exists, is unique in law and is the limit of the delayed
loops for every bounded Lipschitz rule, and, with public price history,
for every rule that is linear plus bounded Lipschitz, the barrier rules
included (Theorem~\ref{tz:thm:loop}). The sentence above that existence
is not proved for any nonlinear rule describes the state of this section
alone.
\end{remark}

\subsection{First-order regularity for Lipschitz rules}\label{rc:sec:fisher}

Write $Y=Q/\sz$ and $h=\eta/\sz$, and let $\pi_t$ be the conditional law
of $\mu_t$ given $\F_t$.

\begin{assumption}\label{rc:A}
$\Sigma>0$; $\eta$ is Lipschitz, and $\ell\ge0$ is the Lipschitz
constant of $h=\eta/\sz$; the loop is a closed loop of
Definition~\ref{rc:def:loop} with $\tau\ge0$; and
$\mu_0=\zeta_0+\sqrt{v_0}\,g_0$ with $v_0\ge0$, $\G_0$-measurable
random variables $\zeta_0$ and $g_0$, $g_0$ standard normal and
independent of $\zeta_0$, and $\E\exp(\theta_0\mu_0^2)<\infty$ for some
$\theta_0>0$.
\end{assumption}

Let $\gamma$ be the solution of the Riccati equation of the linear rule
with loading $\ell$,
\begin{equation}\label{rc:eq:riccati}
 \dot\gamma_t=\Sigma-2a\gamma_t-\ell^2\gamma_t^2,\qquad\gamma_0=v_0,
 \qquad
 \gamma_\infty=\frac{\sqrt{a^2+\ell^2\Sigma}-a}{\ell^2},
\end{equation}
where $\gamma_\infty$ is read as its limit $\Sigma/(2a)$ when $\ell=0$
and $a>0$. Then $\gamma_t>0$ for $t>0$.

\begin{lemma}[reference measure]\label{rc:lem:ref}
Under Assumption~\ref{rc:A} and for every $T>0$,
$\Lambda_t^{-1}=\exp\bigl(-\int_0^th(\mu_s-p_{(s-\tau)^+})\,dB_s
-\tfrac12\int_0^th(\mu_s-p_{(s-\tau)^+})^2ds\bigr)$ is a martingale on
$[0,T]$. Under $d\tilde\Pp=\Lambda_T^{-1}d\Pp$ the processes $W$ and $Y$
are independent Brownian motions on $[0,T]$, independent of $\mu_0$,
whose law is unchanged.
\end{lemma}

\begin{proof}
Write $h_s$ for the integrand. Then
$h_s^2\le2h(0)^2+4\ell^2(\mu_s^2+p_{s'}^2)$ with $s'=(s-\tau)^+$. By
Jensen's inequality $\exp(\vartheta p_{s'}^2)\le
\E[\exp(\vartheta\mu_{s'}^2)\mid\F_{s'}]$ for $\vartheta>0$, so
$\E\exp(\vartheta(\mu_s^2+p_{s'}^2))\le\sup_{r\le T}
\E\exp(2\vartheta\mu_r^2)$. Since
$\mu_r=e^{-ar}\mu_0+N_r$ with $N_r$ centred Gaussian, independent of
$\mu_0$, of variance at most $\Sigma T$, the right side is finite for
$\vartheta$ small. For an interval $J\subset[0,T]$ of length $|J|$,
Jensen's inequality in time gives
$\E\exp(\tfrac12\int_Jh_s^2ds)\le|J|^{-1}\int_J\E\exp(\tfrac12|J|h_s^2)ds$,
which is finite when $|J|$ is small. Novikov's criterion on a finite
partition of $[0,T]$ into such intervals gives the martingale property.
Girsanov's theorem for the two-dimensional Brownian motion $(W,B)$ with
the drift $(0,h)$ gives the rest; $\mu_0$ is $\G_0$-measurable and
$\Lambda_0=1$.
\end{proof}

\begin{theorem}[density, score and Fisher information for Lipschitz rules]
\label{rc:thm:fisher}
Let Assumption~\ref{rc:A} hold and let $t>0$ (or $t\ge0$ if $v_0>0$).
Let $\varkappa_s$ be absolutely continuous on $[0,t]$ with
$\varkappa_t=1$, $\varkappa_0=0$ if $v_0=0$, and
$\int_0^t\dot\varkappa_s^2ds<\infty$, and put
\[
 \Xi_t=\frac{\varkappa_0}{\sqrt{v_0}}\,g_0
 +\frac1{\sqrt\Sigma}\int_0^t(\dot\varkappa_s+a\varkappa_s)\,dW_s
 -\int_0^th'\bigl(\mu_s-p_{(s-\tau)^+}\bigr)\varkappa_s\,dB_s ,
\]
the first term being absent if $v_0=0$.
\begin{enumerate}
\item[(i)] For every $\psi\in C_b^1(\R)$,
$\ \pi_t(\psi')=\E[\psi(\mu_t)\,\Xi_t\mid\F_t]$ almost surely.
\item[(ii)] Almost surely $\pi_t$ has a density $f_t$ that is
absolutely continuous, with $f_t'\in L^1$ and
$f_t'(x)=-\xi_t(x)f_t(x)$ for almost every $x$, where
$\xi_t(\mu_t)=\E[\Xi_t\mid\F_t\vee\sigma(\mu_t)]$. The Fisher
information $J_t=\int(f_t')^2/f_t$ satisfies
$J_t\le\E[\Xi_t^2\mid\F_t]<\infty$ almost surely, and
\[
 \E J_t\le\frac1{\gamma_t}.
\]
\item[(iii)] With $V_t$ the conditional variance,
$V_tJ_t\ge1$, $\sup_xf_t(x)\le\tfrac12\sqrt{J_t}$,
$\int f_t|\log f_t|<\infty$, and
\[
 \E V_t\ \ge\ \E\bigl[J_t^{-1}\bigr]\ \ge\ \gamma_t .
\]
\item[(iv)] For the linear rule $\eta(e)=\sz\ell e$ with a Gaussian
prior of variance $v_0$, $J_t=1/\gamma_t=1/V_t$. The bounds in (ii) and
(iii) are therefore attained.
\end{enumerate}
In particular, for the barrier rule
$\eta(e)=M\,\mathrm{sign}(e)(|e|-L)_+$ one has $\ell=M/\sz$, and the
time-averaged pricing-error variance of every closed loop is at least
$\liminf_H\frac1H\int_0^H\gamma_t\,dt=\gamma_\infty$ when $a>0$.
\end{theorem}

\begin{proof}
\emph{Step 1: a shift of the driving noise.}
Let $k_s=\Sigma^{-1/2}\int_0^s(\dot\varkappa_r+a\varkappa_r)\,dr$. For
$\theta\in\R$ replace $W$ by $W+\theta k$ and, if $v_0>0$, $g_0$ by
$g_0+\theta\varkappa_0/\sqrt{v_0}$. The state becomes
$\mu^\theta_s=\mu_s+\theta\varkappa_s$, because
$\varkappa$ solves $\dot\varkappa=-a\varkappa+\sqrt\Sigma\,\dot k$ with
the initial value $\varkappa_0$. Under $\tilde\Pp$ the triple
$(g_0,W,Y)$ is independent of $\zeta_0$ and consists of a standard
normal variable and two independent Brownian motions
(Lemma~\ref{rc:lem:ref}). The price $p$ is $(\F_t)$ adapted and hence
indistinguishable from a functional of $Y$, which the shift does not
move. The Cameron--Martin formula gives, for every bounded
$\F_t$-measurable $G$ and $\psi\in C_b^1$,
\begin{equation}\label{rc:eq:cm}
 \tilde\E\bigl[\psi(\mu_t^\theta)\Lambda_t^\theta G\bigr]
 =\tilde\E\bigl[\psi(\mu_t)\Lambda_tG\,\mathcal E_\theta\bigr],
 \qquad
 \mathcal E_\theta=\exp\Bigl(\theta N-\frac{\theta^2}2\langle N\rangle\Bigr),
\end{equation}
where $N=\varkappa_0g_0/\sqrt{v_0}+\int_0^t\dot k_s\,dW_s$,
$\langle N\rangle=\varkappa_0^2/v_0+\int_0^t\dot k_s^2ds$, and
$\Lambda^\theta$ is $\Lambda$ with $\mu$ replaced by $\mu^\theta$.

\emph{Step 2: differentiation.} Under $\Pp$,
$R^\theta:=\Lambda_t^\theta/\Lambda_t=\exp(\int_0^t\Delta^\theta_sdB_s
-\tfrac12\int_0^t(\Delta_s^\theta)^2ds)$ with
$\Delta^\theta_s=h(\mu_s+\theta\varkappa_s-p_{s'})-h(\mu_s-p_{s'})$ and
$|\Delta^\theta_s|\le\ell|\theta||\varkappa_s|$. Hence
$\E(R^\theta-1)^2\le\exp(\ell^2\theta^2\int_0^t\varkappa_s^2ds)-1$, so
$(R^\theta-1)/\theta$ is bounded in $L^2(\Pp)$ as $\theta\to0$. For
$s>0$ the law of $\mu_s$ under $\tilde\Pp$ given $Y$ is the
unconditional law, which has a density because $\Sigma>0$, so
$\mu_s-p_{s'}$ has a density under $\tilde\Pp$ and under $\Pp$. A
Lipschitz function is differentiable almost everywhere, so
$\Delta^\theta_s/\theta\to h'(\mu_s-p_{s'})\varkappa_s$ for almost every
$(s,\omega)$, boundedly, and
$(R^\theta-1)/\theta\to\int_0^th'(\mu_s-p_{s'})\varkappa_s\,dB_s$ in
$L^2(\Pp)$. Writing \eqref{rc:eq:cm} under $\Pp$ as
$\E[\psi(\mu_t+\theta)R^\theta G]=\E[\psi(\mu_t)G\,\mathcal E_\theta]$
(recall $\varkappa_t=1$) and differentiating at $\theta=0$ gives
\[
 \E[\psi'(\mu_t)G]+\E\Bigl[\psi(\mu_t)G\int_0^th'\varkappa\,dB\Bigr]
 =\E[\psi(\mu_t)G\,N] ,
\]
which is (i), since $N-\int_0^th'\varkappa\,dB=\Xi_t$.

\emph{Step 3: density and score.} Under $\Pp$ the three terms of
$\Xi_t$ are orthogonal, because $g_0$, $W$ and $B$ are independent and
the last two terms are stochastic integrals. With $|h'|\le\ell$,
\begin{equation}\label{rc:eq:cost}
 \E\,\Xi_t^2\le\frac{\varkappa_0^2}{v_0}+\int_0^t\Bigl[
 \frac{(\dot\varkappa_s+a\varkappa_s)^2}{\Sigma}+\ell^2\varkappa_s^2\Bigr]ds
 <\infty .
\end{equation}
Apply (i) to a countable family of $\psi$ that is dense in $C_c^1$.
Almost surely the distributional derivative of the measure $\pi_t$ is
the finite signed measure $-\xi_t\pi_t$, whose total variation is at
most $(\pi_t(\xi_t^2))^{1/2}$. A finite measure on $\R$ whose derivative
is a finite signed measure $\nu$ has the density
$x\mapsto\nu((-\infty,x])$, which is of bounded variation. Since then
$\nu=-\xi_t\pi_t$ is absolutely continuous with respect to Lebesgue
measure, the density $f_t$ is absolutely continuous with
$f_t'=-\xi_tf_t$. Therefore
$J_t=\pi_t(\xi_t^2)\le\E[\Xi_t^2\mid\F_t]$ by Jensen's inequality for
conditional expectations.

\emph{Step 4: the optimal direction.} Let $j_s=1/\gamma_s$ on the set
where $\gamma_s>0$. By \eqref{rc:eq:riccati},
$\dot j=2aj-\Sigma j^2+\ell^2$, and
\[
 \frac{(\dot\varkappa+a\varkappa)^2}{\Sigma}+\ell^2\varkappa^2
 -\frac{d}{ds}\bigl(j\varkappa^2\bigr)
 =\Bigl(\frac{\dot\varkappa+a\varkappa}{\sqrt\Sigma}
 -\sqrt\Sigma\,j\varkappa\Bigr)^2 .
\]
The right side vanishes for $\dot\varkappa=(\Sigma j-a)\varkappa$,
$\varkappa_t=1$. If $v_0>0$ this direction has
$\varkappa_0>0$ and the right side of \eqref{rc:eq:cost} equals
$j_0\varkappa_0^2+[j\varkappa^2]_0^t=j_t$. If $v_0=0$ then
$j_s\sim1/(\Sigma s)$ at $0$, the solution is
$\varkappa_s=\gamma_s\,\exp(-\int_s^t(a+\ell^2\gamma_r)dr)/\gamma_t$
by \eqref{rc:eq:riccati}, it vanishes linearly at $0$ with
$j_s\varkappa_s^2\to0$, and \eqref{rc:eq:cost} again equals $j_t$.
Hence $\E J_t\le\E\,\Xi_t^2\le1/\gamma_t$.

\emph{Step 5.} With $m=\pi_t(x)$, $\int|x-m||f_t'|\le(V_tJ_t)^{1/2}$,
so $(x-m)f_t$ has limits at $\pm\infty$, which vanish because it is
integrable. Then $1=-\int(x-m)f_t'\le(V_tJ_t)^{1/2}$. Next
$2\sup f_t\le\int|f_t'|\le\sqrt{J_t}$. A bounded density with a finite
second moment has $\int f|\log f|<\infty$. Finally
$\E V_t\ge\E[1/J_t]\ge1/\E J_t\ge\gamma_t$ by Jensen's inequality.

(iv) For the linear rule the conditional law is Gaussian with the
variance $\gamma_t$ of the Kalman--Bucy filter, by
\eqref{rc:eq:riccati}.
\end{proof}

The bound $\E V_t\ge\gamma_t$ is the noise floor of
Corollary~\ref{fr1:C:floor}, which is proved there for bounded rules and
on time average through the entropy balance. Here it holds for
unbounded Lipschitz rules, at every time, and it comes with the
stronger statement on the Fisher information. The linear rule with the
steepest admissible slope is the most informative Lipschitz rule in the
sense of Fisher.

\begin{remark}[status of the clauses (R1) to (R7) for Lipschitz rules
of linear growth]\label{rc:rem:status}
The following is proved under Assumption~\ref{rc:A}.
\begin{itemize}
\item[(R1)] $\bar B=I$ is an innovation Brownian motion, and the
filtering equation holds in the weak form
$d\pi_t(\psi)=\pi_t(\mathcal L\psi)\,dt+[\pi_t(h_t\psi)-\pi_t(h_t)\pi_t(\psi)]\,dI_t$
for $\psi\in C^2$ with $\psi,\psi',\psi''$ of polynomial growth
(Theorem~\ref{rc:thm:univ} and its proof, with the Gaussian moments of
Assumption~\ref{rc:A}). The equation at every point $x$ is not proved.
\item[(R2)] All four items: finite second moment, $V_t>0$, finite
absolute entropy and $J_t<\infty$ (Theorem~\ref{rc:thm:fisher}).
\item[(R3)] An absolutely continuous density with integrable
derivative. Two continuous derivatives are not proved.
\item[(R4) to (R7)] The first-order integrals are finite:
$\int|f_t'|\le\sqrt{J_t}$ and $\int|x||f_t'|\le(\pi_t(x^2)J_t)^{1/2}$.
Continuity of the entropy, the integrals that contain $f_t''$, the
clause (R6) and the pointwise boundary terms are not proved.
\end{itemize}
The full set (R1) to (R7), and with it the pathwise entropy balance of
Chapter~\ref{ch:mechanism-fragility}, therefore remains an assumption
for unbounded nonlinear rules. The method of this section cannot supply
the second derivative for a rule with a kink: the second variation of
$\Lambda$ along the shift contains $h''$, which for a barrier rule is a
point mass at the kinks, so that the candidate for $f_t''$ involves the
local time of the reference error at $\pm L$ integrated against $dB$.
Whether $f_t$ is twice continuously differentiable at the two moving
points $p_{(t-\tau)^+}\pm L$ is open, and clause (R3) as written may
fail there. For a rule $\sz\beta e+g(e)$ with $g$ bounded and three
times differentiable the natural route to all seven clauses is the one
named in Remarks~\ref{fr1:R:essential}(ii) and~\ref{lf:R:scope}(iii):
remove the bounded part by a change of measure, under which the filter
is the Gaussian filter with the deterministic variance of
\eqref{rc:eq:riccati}, and repeat the Duhamel argument of
Appendix~\ref{app:filter_reg} with the Ornstein--Uhlenbeck kernel
replaced by the kernel of that Gaussian filter. This is not carried out
here.

None of the statements of Section~\ref{la:sec:od} about threshold
profiles uses the entropy balance. Theorem~\ref{la:thm:univ},
Proposition~\ref{la:prop:barrier} and the variance equation
\eqref{la:eq:v} follow from Theorem~\ref{rc:thm:univ}. The pointwise
equation \eqref{la:eq:ks} of Proposition~\ref{la:prop:ks} is used in
Section~\ref{la:sec:od} only for profiles of deterministic shape, where
the density is explicit.
\end{remark}

\subsection{Threshold profiles and the bound \texorpdfstring{$F_c(k/3)$}{Fc(k/3)}}\label{rc:sec:exp}

\begin{proposition}[when the deterministic-shape bound applies]
\label{rc:prop:band}
Let $a>0$ and let a closed loop, with any nonanticipating order rate in
place of the rule, satisfy $L|x_t|\le x_te_t\le\bar L|x_t|$ for
constants $\vk<L\le\bar L$: orders are sent in the direction of the
error and only when $L\le|e|\le\bar L$. Suppose the limits $V$, $m$
and $\Pi$ exist. Then
\[
 \Bigl(1-\frac\vk L\Bigr)m\le\Pi\le\Bigl(1-\frac\vk{\bar L}\Bigr)m
 \le\Bigl(1-\frac\vk{\bar L}\Bigr)c(V).
\]
If in addition $V\ge\bar L^2/3$, then
$\Pi\le\Phi_{k/3}(V)\le F_c(k/3)$.
\end{proposition}

\begin{proof}
$\vk|x|\ge(\vk/\bar L)xe$ and $\vk|x|\le(\vk/L)xe$ pointwise, and
$m\le c(V)$ by Theorem~\ref{rc:thm:univ}. If $V\ge\bar L^2/3$ then
$1-\vk/\bar L\le1-\vk/\sqrt{3V}$ and
$c(V)(1-\sqrt{2k/(3V)})=\Phi_{k/3}(V)$.
\end{proof}

A threshold profile can therefore exceed $F_c(k/3)$ only if its
pricing-error variance is below that of the uniform law on its trading
band. Mean reversion does produce this: it concentrates the error near
zero. The effect is of second order in $a$, and at that order it
competes with the loss $m<c(V)$ caused by fluctuations of the
conditional revenue $c_t$. The rest of this section computes both.

\paragraph{Expansion around the score profiles.}
Fix $L>0$, $M>0$, the rule $\varphi(e)=M\,\mathrm{sign}(e)(|e|-L)_+$ and
$\rho_0=\rho_{L,M}=e^{-U}$ with $\varphi=\cz U'$, as in
Theorem~\ref{la:thm:env}. For $a=0$ the stationary posterior of the
error is $\rho_0$, the noise coefficient of \eqref{la:eq:ks} vanishes,
and $c\equiv\cz$. For small $a>0$ write the stationary posterior as
$\rho_t=\rho_0(1+a\,g_t+O(a^2))$. The following derivation is formal:
it assumes that the closed loop exists, that its posterior solves
\eqref{la:eq:ks}, and that the expansion in $a$ is valid. Write
$\E_0$ for the integral against $\rho_0$. Linearising \eqref{la:eq:ks}
at $(a,\rho)=(0,\rho_0)$, and using $\rho_0'=-U'\rho_0$, gives for
every smooth $\psi$
\begin{align}\label{rc:eq:lin}
 d\,\E_0[\psi g_t]={}&\bigl(-\E_0[e\psi']
 +\Sigma\bigl(-\E_0[\psi'g_t']+\E_0[g_t']\,\E_0[\psi']\bigr)\bigr)dt\notag\\
 &+\sqrt\Sigma\,\bigl(\E_0[\psi g_t']-\E_0[g_t']\,\E_0[\psi]
 -\E_0[(eg_t)']\,\E_0[\psi']\bigr)\,dI_t ,
\end{align}
with $\E_0[g_t]=\E_0[eg_t]=0$, and
$c_t=\cz(1+a\,\E_0[(eg_t)']+O(a^2))$. This is a linear equation with a
constant source and a noise that is linear in the state.

\begin{proposition}[second-order surplus of a threshold profile]
\label{rc:prop:second}
Put $V=\E_0[e^2]$, $m_4=\E_0[e^4]$ and
$R_0=\int|\rho_0'|$.
\begin{enumerate}
\item[(i)] The mean of the stationary solution of \eqref{rc:eq:lin} is
$\bar g(e)=(V-e^2)/(2\Sigma)$. Hence, to first order, the law of the
error is $\rho_0(1+a\bar g)$, its variance is $V+a(V^2-m_4)/(2\Sigma)$,
$\E c_t=\cz(1-aV/\Sigma)$ and the rent is
$\vk\cz(R_0+aR_1)$ with $R_1=\int|\rho_0'|\,\bar g$.
\item[(ii)] Let $\mathsf K=\mathrm{Var}\bigl(\E_0[(eg_t)']\bigr)$ in the
stationary state of \eqref{rc:eq:lin}. Then, whenever $\mathsf K$ is
finite,
\begin{equation}\label{rc:eq:second}
 \frac{\Pi}{\cz}=1-\frac{aV}{\Sigma}-a^2\Bigl(\frac{V^2}{\Sigma^2}
 -\frac{m_4}{2\Sigma^2}+\frac{\mathsf K}{2}\Bigr)
 -\vk\,(R_0+aR_1)+O(a^3)+O(\vk a^2).
\end{equation}
\item[(iii)] In the variables $e=Ly$, $\varepsilon=aL^2/\Sigma$ and
$\tilde M=ML^2/\cz$ the profile depends on $\tilde M$ only:
$V=L^2\mathsf v$, $m_4=L^4\mathsf m_4$, $R_0=\mathsf r_0/L$,
$\mathsf K=(L^4/\Sigma^2)\,\kappa_2$, with functions
$\mathsf v,\mathsf m_4,\mathsf r_0,\kappa_2$ of $\tilde M$. As
$\tilde M\to\infty$, $\mathsf v\to\frac13$, $\mathsf m_4\to\frac15$,
$\mathsf r_0\to1$, and
\[
 \frac{\Pi}{\cz}-\frac{\Phi_{k/3}(L^2/3)}{\cz}
 =\Bigl(\frac{4}{90}-\frac{\kappa_2}{2}\Bigr)\varepsilon^2
 +O(\varepsilon^3)+O(\vk\varepsilon^2/L)
\]
for the limiting hard barrier, if $\kappa_2$ has a finite limit. In
that limit a threshold profile lies above the deterministic-shape
envelope at second order if and only if $\kappa_2<4/45$.
\end{enumerate}
\end{proposition}

\begin{proof}[Derivation]
(i) Taking expectations in \eqref{rc:eq:lin}, the noise drops out. An
even $\bar g$ has $\E_0[\bar g']=0$, and the stationary equation is
$\Sigma\,\E_0[\psi'\bar g']=-\E_0[e\psi']$ for all $\psi$, that is
$\bar g'=-e/\Sigma$. The constant is fixed by $\E_0[\bar g]=0$. Then
$\E_0[(e\bar g)']=\E_0[\bar g+e\bar g']=-V/\Sigma$.

(ii) Theorem~\ref{rc:thm:univ}(ii) in the stationary state gives
$\E c_t^2=\cz^2(1-2aV'/\Sigma)$ exactly, with $V'$ the variance of the
error, and $V'$ is known to first order by (i). Since
$\mathrm{Var}(c_t)=\cz^2a^2\mathsf K+O(a^3)$,
\[
 \frac{(\E c_t)^2}{\cz^2}=1-\frac{2aV}{\Sigma}
 -\frac{a^2(V^2-m_4)}{\Sigma^2}-a^2\mathsf K+O(a^3),
\]
and the square root is the revenue term of \eqref{rc:eq:second}. The
rent is known to first order by (i), and its second-order term carries
the factor $\vk$.

(iii) The scaling is that of \eqref{rc:eq:lin}. For the uniform law on
$[-1,1]$, $\mathsf v^2-\mathsf m_4/2=\frac1{90}$, $\mathsf r_0=1$ and
$R_1=-\varepsilon/(3L)$, so that
$\Pi/\cz=(1-\vk/L)(1-\varepsilon/3)-(\frac1{90}+\frac{\kappa_2}2)\varepsilon^2$
up to the stated errors, while
$\Phi_{k/3}(L^2/3)/\cz=(1-\vk/L)(1-\frac\varepsilon3-\frac{\varepsilon^2}{18}+\dots)$.
\end{proof}

Without fluctuations a hard barrier would beat the envelope by
$\frac{4}{90}\varepsilon^2$, which is the gain from a variance
$L^2(\frac13-\frac{2}{45}\varepsilon)$ below that of the uniform law.
The constant $\kappa_2$ measures what the fluctuations take back. It is
the solution of a linear problem: with $G$ the coefficients of $g_t$ in
a basis of polynomials orthonormal for $\rho_0$, equation
\eqref{rc:eq:lin} reads $dG=(\mathsf AG+\mathsf s)\,dt+\mathsf NG\,dI$,
the stationary covariance $\mathsf C$ of $G$ solves
\begin{equation}\label{rc:eq:lyap}
 \mathsf A\mathsf C+\mathsf C\mathsf A^{\top}
 +\mathsf N\mathsf C\mathsf N^{\top}
 +\mathsf N\bar G\bar G^{\top}\mathsf N^{\top}=0,
\end{equation}
and a stationary covariance exists if and only if the spectral radius
$r$ of $\mathsf C\mapsto\mathsf X$,
$\mathsf A\mathsf X+\mathsf X\mathsf A^{\top}=-\mathsf N\mathsf C\mathsf N^{\top}$,
is below one.

\begin{numresult}[the fluctuation constant]\label{rc:num:kappa}
With polynomials of degree up to $120$ (values stable to four digits
from degree $40$ on for $\tilde M\le50$, and to three significant digits
at $\tilde M=160$, where degrees $40$, $60$ and $80$ give $2.3529$,
$2.3554$ and $2.3560$), units $L=\Sigma=\sz=1$:
\begin{center}
\begin{tabular}{@{}lrrrrrrrr@{}}
\toprule
$\tilde M$ & $0.5$ & $2$ & $4$ & $8$ & $20$ & $50$ & $110$ & $160$\\
\midrule
$\mathsf v\,\mathsf r_0^2$ & $0.4529$ & $0.3968$ & $0.3756$ & $0.3600$ & $0.3467$ & $0.3396$ & $0.3365$ & $0.3356$\\
$\kappa_2$ & $0.2183$ & $0.1403$ & $0.1322$ & $0.1397$ & $0.1812$ & $0.3089$ & $0.7860$ & $2.3555$\\
$r$ & & & & & $0.720$ & & $0.920$ & $0.971$\\
\bottomrule
\end{tabular}
\end{center}
The computed mean reproduces $\bar g$ to $10^{-7}$. The constant
$\kappa_2$ exceeds $4/45=0.0889$ at every stiffness, with a minimum of
about $0.13$ near $\tilde M=4$. The spectral radius reaches one at
$\tilde M_c=196$, and $\kappa_2\to\infty$ as
$\tilde M\uparrow\tilde M_c$: beyond that stiffness the linearised
filter around the score profile has no stationary second moment. As a
check on the expansion, at $a=0.05$, $L=1$, $M=8$, $k=\frac1{10}$ the
lattice filter gives a surplus $0.6632$ and $\mathrm{Var}(c_t)=3.0\times10^{-4}$,
against $0.6632$ and $3.5\times10^{-4}$ from \eqref{rc:eq:second}.
\end{numresult}

Two consequences follow for small $a$, within the expansion. First, a
threshold profile of fixed stiffness loses to the envelope already at
leading order. Maximising the first-order part of
\eqref{rc:eq:second} over $L$ gives
\[
 \frac{\Pi}{\cz}=1-\frac{3}{2^{2/3}}
 \Bigl(\frac{a\vk^2}{\Sigma}\Bigr)^{1/3}
 \bigl(\mathsf v\,\mathsf r_0^2\bigr)^{1/3}+O(a^{2/3}),
 \qquad
 \frac{F_c(k/3)}{\cz}=1-\frac{3}{2^{2/3}}
 \Bigl(\frac{a\vk^2}{\Sigma}\Bigr)^{1/3}3^{-1/3}+O(a^{2/3}),
\]
and $\mathsf v\,\mathsf r_0^2>\frac13$ for every finite $\tilde M$ by
\eqref{la:eq:tv}. Second, the loss cannot be removed by hardening the
barrier, because the second-order term then grows without bound, and
at no stiffness is $\kappa_2$ below the value $4/45$ that a hard
barrier would need. Evaluating \eqref{rc:eq:second} over $L$ and
$\tilde M\in\{8,20,50,110,160\}$ (for softer barriers $\tilde M\le2$ the
$O(\varepsilon^2)$ coefficient $\mathsf v^2-\mathsf m_4/2+\kappa_2/2$ is
negative, so an unconstrained search over large $L$ leaves the
small-$\varepsilon$ regime) gives a best surplus below $F_c(k/3)$ by
$0.0009$, $0.0014$, $0.0019$ and $0.0023$ (in units of $\cz$) at
$a=0.002$, $0.005$, $0.01$ and $0.02$ with $k=\frac1{10}$,
$\Sigma=\sz=1$. To second order in the mean-reversion rate,
$F_c(k/3)$ is not reached by threshold profiles. This is a statement
about an expansion and not a theorem: the remainder is not bounded, and
profiles with $\tilde M>\tilde M_c$ are outside its range.

\begin{numresult}[threshold profiles at the benchmark]\label{rc:num:bench}
Parameters of Numerical result~\ref{la:num:filter}:
$\sz=\Sigma=1$, $a=\frac14$, $k=\frac1{10}$, $F_c(k/3)=0.55848$. Here
$\varepsilon=aL^2\approx0.33$ to $0.39$ and the expansion is not accurate. The
posterior is computed over $T=5000$ by the exact Bayes filter of the
model with time step $h=2.5\times10^{-4}$ on a lattice of mesh $0.025$
on $[-6,6]$, for three steps $h$, $2h$, $4h$ driven by the same path,
and the surplus is extrapolated to $h=0$ by three-step Richardson
extrapolation $(8\Pi(h)-6\Pi(2h)+\Pi(4h))/3$. The estimator is
$c_t-\vk\int|\varphi|\rho_t$ with the control variate
$\Sigma-2av_t-c_t^2/\sz^2$, whose mean vanishes by
Theorem~\ref{rc:thm:univ}(ii); this reduces the standard error by a
factor of about twenty. The programs and stored scan outputs are
distributed in \nolinkurl{verification/generators/v370_law4_reg_ceil}.
\begin{center}\small
\begin{tabular}{@{}rrrrrr@{}}
\toprule
$M$ & $L$ & $\Pi(h)$ & extrapolated $\Pi$ (s.e.) & $\Pi-F_c(k/3)$ & $V$\\
\midrule
$20$ & $1.15$ & $0.55934$ & $0.55950$ ($0.00007$) & $+0.00102$ & $0.6381$\\
$30$ & $1.15$ & $0.55804$ & $0.55877$ ($0.00009$) & $+0.00029$ & $0.5916$\\
$30$ & $1.25$ & $0.55752$ & $0.55836$ ($0.00011$) & $-0.00012$ & $0.6692$\\
$40$ & $1.20$ & $0.55709$ & $0.55887$ ($0.00016$) & $+0.00039$ & $0.6030$\\
\bottomrule
\end{tabular}
\end{center}
\end{numresult}

At $(M,L)=(20,1.15)$ both the finest-step estimate $0.55934$ and the
three-step extrapolated surplus $0.55950$ ($0.00007$) exceed
$F_c(k/3)=0.55848$, the latter by $+0.00102$ (about $14$ block standard
errors), with $V=0.6381>L^2/3=0.4408$ (Proposition~\ref{rc:prop:band}
does not apply because the rule is unbounded above $L$ and has no finite
upper cutoff $\bar L$). At $M=30$ and $M=40$ the finest-step values lie
below $F_c(k/3)$ while the extrapolations at $(30,1.15)$ and $(40,1.20)$
lie $0.00029$ and $0.00039$ above it. Because all four rows use spatial
mesh $0.025$ on $[-6,6]$ and one Brownian path per row, spatial-mesh and
domain-truncation bias are not bounded by the time-step extrapolation;
these numbers alone are numerical evidence and not a proof that
$\mathfrak F>F_c(k/3)$ at $a=\tfrac14$. The half-mesh, quarter-mesh, wider-lattice, halved-step and
fresh-path runs are reported in Numerical result~\ref{tz:num:mesh}: the
excess at $(M,L)=(20,1.15)$ survives all eight runs at that profile and pools to
$0.56006$ (s.e.\ $0.00002$), or $+0.00158$ above $F_c(k/3)=0.55848$.

\subsection{Summary}\label{rc:sec:sum}

\begin{center}
\begin{tabular}{@{}>{\raggedright\arraybackslash}p{0.30\textwidth}>{\raggedright\arraybackslash}p{0.33\textwidth}>{\raggedright\arraybackslash}p{0.30\textwidth}@{}}
\toprule
Statement & proved & open or computed only\\
\midrule
collapse bound for rules of linear growth &
every closed loop, no regularity, no convergence of averages
(Thm.~\ref{rc:thm:univ}); loops with any delay $\tau>0$ exist
(Thm.~\ref{rc:thm:delay}); the loop with $\tau=0$ for linear plus
bounded Lipschitz rules, with public price history
(Thm.~\ref{tz:thm:loop}) &
strictness of the loop with $\tau=0$ for barrier rules; rules outside
that class (Rem.~\ref{tz:rem:open})\\[2pt]
filter regularity for Lipschitz rules &
density, score, entropy, Fisher information with the sharp bound
$\E J_t\le1/\gamma_t$, floor $\E V_t\ge\gamma_t$
(Thm.~\ref{rc:thm:fisher}) &
second derivatives and clauses (R4) to (R7); the entropy balance\\[2pt]
$F_c(k/3)$ as a ceiling for threshold profiles &
holds when $V\ge\bar L^2/3$ (Prop.~\ref{rc:prop:band}) &
not reached to second order in $a$
(Num.~\ref{rc:num:kappa}); exceeded at the benchmark by computation ($+0.00158$ pooled at $M=20$, $L=1.15$ across refined meshes, wider lattices, fresh paths and halved step, Num.~\ref{tz:num:mesh}); no certificate and no analytic mechanism\\
\bottomrule
\end{tabular}
\end{center}
\par\endgroup

% ===== module tz: closed loops without reaction delay, and the mesh study of the threshold ceiling (Section 10.10 of Chapter 10) =====
% Continues Section 10.9 (module rc). Bibliography entries used:
% fujisakikallianpurkunita1972, liptsershiryaev2001, karatzasshreve1991.
\begingroup\sloppy
\providecommand{\E}{}\renewcommand{\E}{\mathbb E}
\providecommand{\R}{}\renewcommand{\R}{\mathbb R}
\providecommand{\F}{}\renewcommand{\F}{\mathcal F}
\providecommand{\G}{}\renewcommand{\G}{\mathcal G}
\providecommand{\Pp}{}\renewcommand{\Pp}{\mathbb P}
\providecommand{\sz}{}\renewcommand{\sz}{\sigma_z}
\providecommand{\vk}{}\renewcommand{\vk}{\varkappa}
\providecommand{\cz}{}\renewcommand{\cz}{c_0}
\providecommand{\Po}{}\renewcommand{\Po}{\mathbb P^{\circ}}
\providecommand{\Eo}{}\renewcommand{\Eo}{\mathbb E^{\circ}}
\providecommand{\pp}{}\renewcommand{\pp}{\mathfrak p}
\providecommand{\Yt}{}\renewcommand{\Yt}{\widetilde Y}
\providecommand{\Ad}{}\renewcommand{\Ad}{\mathcal A_T}
\section{Closed loops without reaction delay, and the threshold ceiling under mesh refinement}\label{tz:sec}

Section~\ref{rc:sec} leaves two things open. The loop in which the
insider reacts to the current price, $\tau=0$, is constructed there only
for $a=0$; for $a>0$ every loop with a delay $\tau>0$ exists, and the
loop without delay is an assumption (Remark~\ref{rc:rem:tau0}). And the
filter runs of Numerical result~\ref{rc:num:bench} place one threshold
profile above $F_c(k/3)$ by $0.00102$ on a single lattice and a single
path.

The first question has a positive answer for the rules that the chapter
uses. The obstruction named in Remark~\ref{rc:rem:tau0} is that the law
of the loop changes along a fixed-point iteration. It disappears when
two candidate prices are compared through their likelihood ratios under
one reference measure, in the conditional mean-square norm, and the
random Lipschitz constant of that comparison is removed by stopping.
The result is existence and uniqueness of the loop without delay for
every rule that is a linear rule plus a bounded Lipschitz rule, with
convergence of the delayed loops of Theorem~\ref{rc:thm:delay} to it as
$\tau\downarrow0$ (Theorems~\ref{tz:thm:fp} and~\ref{tz:thm:loop}). The
penalised barrier rules are of this form. For a bounded Lipschitz rule
the loop is exactly that of Definition~\ref{rc:def:loop}. For a rule
with a linear part the price is the conditional mean given the history
of orders and of quoted prices, and whether the price history can be
dropped is open (Remark~\ref{tz:rem:open}). The Fisher information
bound of Theorem~\ref{rc:thm:fisher} is not needed for existence; it is
uniform in the delay and therefore passes to the limit
(Corollary~\ref{tz:cor:fisher}). For every continuous rule of linear
growth a compactness argument gives a loop in a weaker sense, without
uniqueness, in which the collapse bound still holds
(Proposition~\ref{tz:prop:relaxed}).

The second question is answered by computation in
Section~\ref{tz:sec:mesh}.

\subsection{Rules, loops and the reference system}\label{tz:sec:setup}

\begin{assumption}\label{tz:A}
$a\ge0$, $\Sigma\ge0$, $\sz>0$, $\E\mu_0^8<\infty$, and
\[
 \eta(e)=\sz\bigl(\beta e+g(e)\bigr),\qquad \beta\in\R,\qquad
 |g|\le\Gamma,\qquad |g(e)-g(e')|\le\ell_g|e-e'| .
\]
Write $h=\eta/\sz$.
\end{assumption}

A bounded Lipschitz rule has $\beta=0$. The penalised barrier rule
$\eta(e)=M\,\mathrm{sign}(e)(|e|-L)_+$ equals
$Me-M\max(-L,\min(e,L))$, so it satisfies Assumption~\ref{tz:A} with
$\beta=M/\sz$, $\Gamma=ML/\sz$ and $\ell_g=M/\sz$.

\begin{definition}[loops with public price history]\label{tz:def:wide}
A \emph{closed loop without delay and with public price history} is
defined as the closed loop of Definition~\ref{rc:def:loop} with
$\tau=0$, except that $(\F_t)$ is the usual augmentation of the
filtration generated by the pair $(Q,p)$, and $p$ is a continuous
process with $p_t=\E[\mu_t\mid\F_t]$ for every $t$. The loop is
\emph{strict} if $p$ is adapted to the augmented filtration of $Q$
alone; a strict loop is a closed loop of Definition~\ref{rc:def:loop}.
Under Assumption~\ref{tz:A} put
\[
 \Yt_t=\frac{Q_t}{\sz}+\beta\int_0^tp_s\,ds .
\]
The loop is \emph{canonical} if $p$ is adapted to the augmented
filtration of $\Yt$; that filtration is then $(\F_t)$. For $\beta=0$
canonical and strict mean the same.
\end{definition}

In a loop with public price history the market maker conditions on
past orders and on the prices that were quoted, which are public. In a
canonical loop the price history enters through the single number
$\int_0^tp_s\,ds$.

\paragraph{The reference system.}
Fix $T>0$. Let $(\Omega,\G,(\G_t),\Po)$ satisfy the usual conditions and
carry a $\G_0$-measurable $\mu_0$ and independent $(\G_t)$ Brownian
motions $W$ and $B^\circ$. Let $d\mu_t=-a\mu_t\,dt+\sqrt\Sigma\,dW_t$,
\[
 \Yt_t=\beta\int_0^t\mu_s\,ds+B^\circ_t ,
\]
and let $(\F_t)_{t\le T}$ be the usual augmentation of the filtration
of $\Yt$. Let $\Ad$ be the set of continuous $(\F_t)$-adapted processes
on $[0,T]$. For $r\in\Ad$ put
\begin{gather*}
 \Lambda^r_t=\exp\Bigl(\int_0^tg(\mu_s-r_s)\,dB^\circ_s
 -\frac12\int_0^tg(\mu_s-r_s)^2ds\Bigr),\qquad
 \lambda^r_t=\Eo[\Lambda^r_t\mid\F_t],\\
 \pp(r)_t=\frac{\Eo[\mu_t\Lambda^r_t\mid\F_t]}{\lambda^r_t},\qquad
 S^r_t=\Eo[(\Lambda^r_t)^2\mid\F_t],\qquad U_t=\Eo[\mu_t^2\mid\F_t],
\end{gather*}
and $d\Pp^r=\Lambda^r_T\,d\Po$. Here $\lambda^r$ is a martingale;
$S^r$ is a submartingale (because $(\Lambda^r)^2$ is one for
$(\G_t)$) whose expectation $\Eo(\Lambda^r_t)^2$ is continuous in $t$;
and $U_t+2a\int_0^tU_s\,ds-\Sigma t$ is an $(\F_t)$ martingale, being
the projection of the $(\G_t)$ martingale
$\mu_t^2+2a\int_0^t\mu_s^2\,ds-\Sigma t$ corrected as in the proof of
Lemma~\ref{tz:lem:comp}(i). Each of the three therefore has a version
that is right-continuous with left limits, and these versions are used,
so that suprema over $t$ and hitting times are defined, and inequalities
between them hold up to evanescent sets. The map $\pp$ is nonanticipating: $\pp(r)_t$ depends on $r$
through $(r_s)_{s\le t}$, up to indistinguishability, and $\pp(r)$ is
always taken in the continuous version of
Lemma~\ref{tz:lem:price}(c). Put
$\mu^*=\sup_{t\le T}|\mu_t|$; then $\Eo(\mu^*)^8<\infty$.

\begin{lemma}[the price map]\label{tz:lem:price}
Let Assumption~\ref{tz:A} hold and $r\in\Ad$.
\begin{enumerate}
\item[(a)] $\Lambda^r$ is a $(\G_t)$ martingale, and
$\Eo(\Lambda^r_t)^q\le\exp(\tfrac12q(q-1)\Gamma^2t)$ for $q\ge1$ and for
$q<0$. For every $A\in\G_T$,
$\Po(A)\le e^{\Gamma^2T/2}\Pp^r(A)^{1/2}$.
\item[(b)] Under $\Pp^r$ the process
$B^r=B^\circ-\int_0^{\cdot}g(\mu_s-r_s)\,ds$ is a $(\G_t)$ Brownian
motion independent of $(\mu_0,W)$, the law of $(\mu_0,W)$ is unchanged,
and $Y^r=\Yt-\beta\int_0^{\cdot}r_s\,ds$ satisfies
$dY^r_t=h(\mu_t-r_t)\,dt+dB^r_t$.
\item[(c)] $\pp(r)_t=\E^r[\mu_t\mid\F_t]$. It has a continuous version
with $\pp(r)_0=\E\mu_0$, and under $\Pp^r$
\[
 \pp(r)_t=\E\mu_0-a\int_0^t\pp(r)_s\,ds+\int_0^tc^r_s\,dI^r_s,
 \qquad |c^r_s|\le|\beta|\,v^r_s+\Gamma\sqrt{v^r_s},
\]
where $I^r$ is an $(\F_t)$ Brownian motion under $\Pp^r$ and $v^r_s$ is
the conditional variance of $\mu_s$ given $\F_s$ under $\Pp^r$.
\item[(d)] Let
$R^r=\sup_{t\le T}\max\{S^r_t,\ 1/\lambda^r_t,\
U_t^{1/2}+|\pp(r)_t|\}$. There is a function $\epsilon(N)\to0$ as
$N\to\infty$, depending only on $\Gamma$, $T$ and $\E(\mu^*)^2$, with
$\Po(R^r\ge N)\le\epsilon(N)$ for all $r\in\Ad$.
\item[(e)] Let $w(f,\delta)=\sup\{|f_t-f_s|:|t-s|\le\delta\}$. There is
a function $\varrho(\delta,\varepsilon)$ with
$\varrho(\delta,\varepsilon)\to0$ as $\delta\to0$ for every
$\varepsilon>0$, depending only on
$a,\beta,\Gamma,T$ and $\sup_{t\le T}\E\mu_t^8$, with
$\Po\bigl(w(\pp(r),\delta)\ge\varepsilon\bigr)\le\varrho(\delta,\varepsilon)$
for all $r\in\Ad$.
\end{enumerate}
\end{lemma}

\begin{proof}
(a) Since $|g|\le\Gamma$, Novikov's criterion holds, and
$(\Lambda^r_t)^q$ is the stochastic exponential of
$q\int g\,dB^\circ$ times
$\exp(\tfrac12q(q-1)\int_0^tg^2ds)$. This gives the moment bound when
$q(q-1)\ge0$. By the Cauchy--Schwarz inequality
$\Po(A)=\E^r[(\Lambda^r_T)^{-1}1_A]\le(\Eo(\Lambda_T^r)^{-1})^{1/2}
\Pp^r(A)^{1/2}$, and $\Eo(\Lambda^r_T)^{-1}\le e^{\Gamma^2T}$.

(b) Girsanov's theorem for the Brownian motion $(W,B^\circ)$ with the
drift $(0,g(\mu-r))$; $\mu_0$ is $\G_0$-measurable and $\Lambda_0^r=1$.
Then $dY^r=\beta\mu\,dt+dB^\circ-\beta r\,dt
=(\beta(\mu-r)+g(\mu-r))\,dt+dB^r$.

(c) By the Bayes formula and (a),
$\E^r[\mu_t\mid\F_t]=\Eo[\mu_t\Lambda^r_T\mid\F_t]/\Eo[\Lambda^r_T\mid\F_t]$,
and $\Lambda^r_T$ may be replaced by
$\Lambda^r_t=\Eo[\Lambda^r_T\mid\G_t]$ in both terms because $\mu_t$ is
$\G_t$-measurable and $\F_t\subset\G_t$. Under $\Pp^r$ the state $\mu$
is a semimartingale driven by $W$, the observation is
$d\Yt_t=(\beta\mu_t+g(\mu_t-r_t))\,dt+dB^r_t$ with a square-integrable
drift, and $W$ and $B^r$ are independent. The innovations theorem
\citep{fujisakikallianpurkunita1972}
\citep[Theorem~8.1]{liptsershiryaev2001} gives the representation with
$c^r_s$ the conditional covariance of $\mu_s$ and
$\beta\mu_s+g(\mu_s-r_s)$, and a covariance with a variable bounded by
$\Gamma$ is at most $\Gamma\sqrt{v^r_s}$. The $\sigma$-field $\F_0$ is trivial, so $\pp(r)_0=\E\mu_0$: the
density $\exp(-\beta\int_0^T\mu\,dB^\circ-\frac12\beta^2\int_0^T\mu^2ds)$
has expectation one (condition on $(\mu_0,W)$, which is independent of
$B^\circ$), under the corresponding equivalent measure $\Yt$ is a
Brownian motion, and Blumenthal's zero-one law applies.

(d) $(\Lambda^r)^2$ is a $(\G_t)$ submartingale, so
$S^r_t\le\Eo[(\Lambda^r_T)^2\mid\F_t]$, a martingale with mean at most
$e^{\Gamma^2T}$; Doob's inequality gives
$\Po(\sup_tS^r_t\ge N)\le e^{\Gamma^2T}/N$. Under $\Pp^r$ the density of
$\Po$ on $\F_t$ is $1/\lambda^r_t$, a positive martingale with mean
one, so $\Pp^r(\sup_t1/\lambda^r_t\ge N)\le1/N$, and (a) transfers this
to $\Po$. Further $U_t\le\Eo[(\mu^*)^2\mid\F_t]$ and
$|\pp(r)_t|\le\E^r[\mu^*\mid\F_t]$; apply Doob's inequality under $\Po$
and under $\Pp^r$, where $\mu^*$ has the same law by (b), and transfer
by (a).

(e) Under $\Pp^r$, by (c), the inequality of Burkholder, Davis and
Gundy, and $v^r_s\le\E^r[\mu_s^2\mid\F_s]$,
\[
 \E^r|\pp(r)_t-\pp(r)_s|^4\le C|t-s|^2,\qquad
 C=C\bigl(a,\beta,\Gamma,T,\textstyle\sup_{u\le T}\E\mu_u^8\bigr),
\]
because $\E^r(c^r_u)^4\le8\beta^4\E\mu_u^8+8\Gamma^4\E\mu_u^4$ and the
law of $\mu$ under $\Pp^r$ is its law under $\Po$. The proof of the
Kolmogorov--Chentsov theorem \citep[Theorem~2.2.8]{karatzasshreve1991}
bounds $\Pp^r(w(\pp(r),\delta)\ge\varepsilon)$ by a function of
$(\delta,\varepsilon)$ that depends on the process only through $C$ and
tends to zero with $\delta$. Transfer to $\Po$ by (a).
\end{proof}

\subsection{Comparison of two reference prices}\label{tz:sec:comp}

\begin{lemma}[comparison]\label{tz:lem:comp}
Let Assumption~\ref{tz:A} hold, let $r,r'\in\Ad$, and let
\[
 D_t=\Eo\bigl[(\Lambda^r_t-\Lambda^{r'}_t)^2\bigm|\F_t\bigr]
\]
in a version that is right-continuous with left limits; it exists
by (i), which exhibits $D$ as a martingale plus a continuous process.
\begin{enumerate}
\item[(i)] There is a nonnegative process $K$ with
$K_s\le2\Gamma^2D_s+2\ell_g^2\,|r_s-r'_s|^2\,S^{r'}_s$ such that
$D_t-\int_0^tK_s\,ds$ is an $(\F_t)$ martingale under $\Po$. Hence for
every $(\F_t)$ stopping time $\vartheta\le T$ and every $t\le T$,
\begin{gather*}
 \Eo D_{t\wedge\vartheta}\le2\Gamma^2\int_0^t\Eo D_{s\wedge\vartheta}\,ds
 +2\ell_g^2\,\Eo\int_0^{t\wedge\vartheta}|r_s-r'_s|^2S^{r'}_s\,ds,\\
 \Po\Bigl(\sup_{t\le\vartheta}D_t\ge\kappa\Bigr)\le
 \frac{\Eo D_\vartheta}{\kappa}\qquad(\kappa>0).
\end{gather*}
\item[(ii)] $|\lambda^r_t-\lambda^{r'}_t|\le D_t^{1/2}$ and
\[
 \bigl|\pp(r)_t-\pp(r')_t\bigr|\le
 \frac{U_t^{1/2}+|\pp(r')_t|}{\lambda^r_t}\,D_t^{1/2}.
\]
\end{enumerate}
\end{lemma}

\begin{proof}
(i) Put $X=(\Lambda^r-\Lambda^{r'})^2$ and
$\Phi=\Lambda^rg(\mu-r)-\Lambda^{r'}g(\mu-r')$. Since
$d\Lambda^r=\Lambda^rg(\mu-r)\,dB^\circ$, It\^o's formula gives
$X_t=\int_0^t\Phi_s^2\,ds+2\int_0^t(\Lambda^r_s-\Lambda^{r'}_s)\Phi_s\,dB^\circ_s$,
and by Lemma~\ref{tz:lem:price}(a) the stochastic integral is a
$(\G_t)$ martingale $\mathcal M$. Let $K_s=\Eo[\Phi_s^2\mid\F_s]$ (the
optional projection). The conditional expectation
$\Eo[\mathcal M_t\mid\F_t]$ of a $(\G_t)$ martingale is an $(\F_t)$
martingale, and so is
$\Eo[\int_0^t\Phi_s^2ds\mid\F_t]-\int_0^tK_s\,ds$, since for $s<t$ the
conditional expectation of its increment given $\F_s$ is
$\Eo[\int_s^t(\Phi_u^2-\Eo[\Phi_u^2\mid\F_u])\,du\mid\F_s]=0$. The sum
of the two martingales is $D_t-\int_0^tK_s\,ds$. Next
\begin{gather*}
 \Phi=g(\mu-r)(\Lambda^r-\Lambda^{r'})
 +\Lambda^{r'}\bigl(g(\mu-r)-g(\mu-r')\bigr),\\
 \Phi^2\le2\Gamma^2X+2\ell_g^2|r-r'|^2(\Lambda^{r'})^2,
\end{gather*}
and $r$, $r'$ are $(\F_t)$-adapted, which gives the bound on $K$.
Optional stopping gives
$\Eo D_{t\wedge\vartheta}=\Eo\int_0^{t\wedge\vartheta}K_s\,ds$, and
$\int_0^{t\wedge\vartheta}D_s\,ds\le\int_0^tD_{s\wedge\vartheta}\,ds$.
The stopped process $D_{\cdot\wedge\vartheta}$ is a nonnegative
submartingale, and the last inequality is Doob's.

(ii) By the conditional Cauchy--Schwarz inequality,
$|\lambda^r_t-\lambda^{r'}_t|\le D_t^{1/2}$ and
$|\Eo[\mu_t(\Lambda^r_t-\Lambda^{r'}_t)\mid\F_t]|\le U_t^{1/2}D_t^{1/2}$.
With $N^r_t=\Eo[\mu_t\Lambda^r_t\mid\F_t]$,
\[
 \pp(r)_t-\pp(r')_t=\frac{N^r_t-N^{r'}_t}{\lambda^r_t}
 -\pp(r')_t\,\frac{\lambda^r_t-\lambda^{r'}_t}{\lambda^r_t}. \qedhere
\]
\end{proof}

The comparison is made under the one measure $\Po$, in the norm
$\Eo[(\Lambda^r_t-\Lambda^{r'}_t)^2\mid\F_t]^{1/2}$. The price map is
Lipschitz in this norm with the random constant
$(U_t^{1/2}+|\pp(r')_t|)/\lambda^r_t$, which is finite but not bounded.
Lemma~\ref{tz:lem:price}(d) controls it uniformly in $r$ and $r'$ in
probability, and that is enough, because the inequality of (i) may be
stopped.

\subsection{The fixed point and the delay limit}\label{tz:sec:fp}

By Lemma~\ref{tz:lem:price}(b) and (c), a process $p\in\Ad$ with
$p=\pp(p)$ is the price of a loop without delay under $\Pp^p$. For
$\tau>0$ let $r^\tau\in\Ad$ be defined by $r^\tau_t=\E\mu_0$ on
$[0,\tau]$ and $r^\tau_t=\pp(r^\tau)_{t-\tau}$ for $t\ge\tau$, and put
$p^\tau=\pp(r^\tau)$. Because $\pp$ is nonanticipating, $r^\tau$ is
defined on $[n\tau,(n+1)\tau]$ once it is defined on $[0,n\tau]$, as in
the proof of Theorem~\ref{rc:thm:delay}. Under $\Pp^{r^\tau}$ the
processes $(\mu_0,W,B^{r^\tau},\sz Y^{r^\tau},p^\tau)$ form the closed
loop with delay $\tau$ of that theorem: $Y^{r^\tau}$ and $\Yt$ generate
the same filtration, since $r^\tau$ on $[n\tau,(n+1)\tau]$ is a
functional of either path up to $n\tau$.

\begin{theorem}[fixed point of the price map]\label{tz:thm:fp}
Let Assumption~\ref{tz:A} hold and $T>0$.
\begin{enumerate}
\item[(i)] There is at most one $p\in\Ad$ with $p=\pp(p)$, up to
indistinguishability.
\item[(ii)] As $\tau\downarrow0$,
$\sup_{t\le T}|p^\tau_t-p_t|\to0$ in $\Po$-probability for a process
$p\in\Ad$, and $p=\pp(p)$.
\item[(iii)] $\Eo|\Lambda^{r^\tau}_T-\Lambda^p_T|\to0$. Hence
$\Pp^{r^\tau}\to\Pp^p$ in total variation on $\G_T$.
\end{enumerate}
\end{theorem}

\begin{proof}
(i) Let $p=\pp(p)$ and $q=\pp(q)$ and apply
Lemma~\ref{tz:lem:comp} with $r=p$, $r'=q$. By (ii) of the lemma
$|p_s-q_s|^2S^q_s\le\Theta_sD_s$ with
$\Theta_s=S^q_s(U_s^{1/2}+|q_s|)^2/(\lambda^p_s)^2$. Let
$\vartheta_N=\inf\{t:\Theta_t\ge N\}\wedge T$. By (i) of the lemma
$f(t)=\Eo D_{t\wedge\vartheta_N}$ is bounded, by
$2\Eo(\Lambda^p_T)^2+2\Eo(\Lambda^q_T)^2$, and satisfies
$f(t)\le(2\Gamma^2+2\ell_g^2N)\int_0^tf(s)\,ds$, so $f=0$ by
Gronwall's lemma, and $D=0$ on $[0,\vartheta_N]$. Since
$\sup_{t\le T}\Theta_t<\infty$ almost surely
(Lemma~\ref{tz:lem:price}(d)), $\vartheta_N=T$ for large $N$. Hence
$D=0$ on $[0,T]$, and $p=q$ by (ii) of the lemma and continuity.

(ii) Let $0<\tau,\tau'\le\delta$, write $r=r^\tau$, $r'=r^{\tau'}$,
$p=p^\tau$, $q=p^{\tau'}$, and let $D$ be as in
Lemma~\ref{tz:lem:comp}. For $s\le T$,
\[
 |r_s-r'_s|\le|p_{(s-\tau)^+}-p_s|+|p_s-q_s|+|q_s-q_{(s-\tau')^+}|
 \le w_s+\frac{U_s^{1/2}+|q_s|}{\lambda^r_s}\,D_s^{1/2},
\]
where $w_s=\sup_{u\le s}|p_u-p_{(u-\tau)^+}|
+\sup_{u\le s}|q_u-q_{(u-\tau')^+}|$ is continuous, adapted and
nondecreasing. For $N\ge1$ and $\varepsilon>0$ let
\[
 \vartheta=\inf\Bigl\{t:\ \max\Bigl(S^{r'}_t,\ \frac1{\lambda^r_t},\
 U_t^{1/2}+|q_t|\Bigr)\ge N\ \text{ or }\ w_t\ge\varepsilon\Bigr\}
 \wedge T .
\]
For $s<\vartheta$,
$|r_s-r'_s|^2S^{r'}_s\le2N\varepsilon^2+2N^5D_s$, so by
Lemma~\ref{tz:lem:comp}(i)
\[
 \Eo D_{t\wedge\vartheta}\le(2\Gamma^2+4\ell_g^2N^5)\int_0^t
 \Eo D_{s\wedge\vartheta}\,ds+4\ell_g^2NT\varepsilon^2 ,
\]
and Gronwall's lemma gives
$\Eo D_\vartheta\le4\ell_g^2NT\varepsilon^2\,
e^{(2\Gamma^2+4\ell_g^2N^5)T}$.
By Lemma~\ref{tz:lem:price}(d) and (e),
$\Po(\vartheta<T)\le2\epsilon(N)+2\varrho(\delta,\varepsilon/2)$.
Therefore, for every $\kappa>0$,
\[
 \Po\Bigl(\sup_{t\le T}D_t\ge\kappa\Bigr)\le2\epsilon(N)
 +2\varrho(\delta,\varepsilon/2)+\frac{4\ell_g^2NT\varepsilon^2}{\kappa}\,
 e^{(2\Gamma^2+4\ell_g^2N^5)T}.
\]
Choose $N$ large, then $\varepsilon$ small, then $\delta$ small: the
left side tends to zero as $\delta\to0$, uniformly in
$\tau,\tau'\le\delta$. On the event $\{R^r\vee R^{r'}<N\}$,
Lemma~\ref{tz:lem:comp}(ii) gives
$\sup_t|p_t-q_t|\le N^2\sup_tD_t^{1/2}$. Hence $(p^\tau)$ is a Cauchy
family for uniform convergence in probability as $\tau\downarrow0$. Its
limit $p$ is continuous and adapted, and
$\sup_t|r^\tau_t-p_t|\le w(p^\tau,\tau)+\sup_t|p^\tau_t-p_t|\to0$ in
probability by Lemma~\ref{tz:lem:price}(e).

To identify the limit apply Lemma~\ref{tz:lem:comp} with $r=r^\tau$ and
$r'=p$, and stop at
$\vartheta=\inf\{t:S^p_t\ge N\text{ or }|r^\tau_t-p_t|\ge\varepsilon\}\wedge T$.
Then
$\Eo D_\vartheta\le2\ell_g^2NT\varepsilon^2e^{2\Gamma^2T}$ and
$\Po(\vartheta<T)\le\epsilon(N)+\Po(\sup_t|r^\tau_t-p_t|\ge\varepsilon)$,
so $\sup_tD_t\to0$ in probability as $\tau\downarrow0$. By
Lemma~\ref{tz:lem:comp}(ii) and Lemma~\ref{tz:lem:price}(d),
$\sup_t|p^\tau_t-\pp(p)_t|\to0$ in probability. Hence $\pp(p)=p$.

(iii) In the last step $D_T\to0$ in probability, so
$\Lambda^{r^\tau}_T-\Lambda^p_T\to0$ in probability by the conditional
Chebyshev inequality. The family is bounded in $L^2(\Po)$ by
Lemma~\ref{tz:lem:price}(a), hence uniformly integrable.
\end{proof}

\begin{theorem}[closed loops without delay]\label{tz:thm:loop}
Let Assumption~\ref{tz:A} hold, with any $a\ge0$.
\begin{enumerate}
\item[(i)] \emph{Existence.} For every $T>0$ there is a canonical
closed loop without delay and with public price history on $[0,T]$
(Definition~\ref{tz:def:wide}), and the loops for different $T$ are
consistent. If $\beta=0$, that is, for every bounded Lipschitz rule,
the loop is strict: it is a closed loop of
Definition~\ref{rc:def:loop} with $\tau=0$.
\item[(ii)] \emph{Uniqueness.} The law of $(\mu_0,W,B,Q,p)$ on $[0,T]$
is the same in all canonical loops with the same rule and the same law
of $\mu_0$. In particular, for a bounded Lipschitz rule the closed loop
of Definition~\ref{rc:def:loop} with $\tau=0$ is unique in law.
\item[(iii)] \emph{Delay limit.} As $\tau\downarrow0$ the law of
$(\mu_0,W,B,Q,p)$ on $[0,T]$ in the closed loop with delay $\tau$ of
Theorem~\ref{rc:thm:delay} converges weakly to its law in the canonical
loop without delay.
\item[(iv)] \emph{Collapse.} In the canonical loop the statements (i)
to (iii) of Theorem~\ref{rc:thm:univ} hold, with $(\F_t)$ the filtration
of $\Yt$. In particular they hold in the canonical loop without delay and
with public price history of every penalised barrier rule
$\eta(e)=M\,\mathrm{sign}(e)(|e|-L)_+$, for every $a>0$.
\end{enumerate}
\end{theorem}

\begin{proof}
(i) Take a reference system and the fixed point $p$ of
Theorem~\ref{tz:thm:fp}. Under $\Pp^p$ put $B=B^p$ and $Q=\sz Y^p$. By
Lemma~\ref{tz:lem:price}(b), $W$ and $B$ are independent Brownian
motions, $\mu$ is the state, and $dQ=\eta(\mu-p)\,dt+\sz\,dB$. By
Lemma~\ref{tz:lem:price}(c), $p_t=\pp(p)_t=\E^p[\mu_t\mid\F_t]$. The
process $Q/\sz+\beta\int p\,ds$ is the process $\Yt$ of the reference
system, so $p$ is adapted to the filtration of $\Yt$; and $Q$ and $p$
are adapted to that filtration while $\Yt$ is a functional of $(Q,p)$,
so $(\F_t)$ is the augmented filtration of the pair $(Q,p)$. This is a
canonical loop. If $\beta=0$ then $\Yt=Q/\sz$ and the loop is strict.
For $T'>T$ the restriction to $[0,T]$ of the fixed point on $[0,T']$
is a fixed point on $[0,T]$, because $\pp$ is nonanticipating, and
$\Pp^p$ restricted to $\G_T$ has the density $\Lambda^p_T$; by
Theorem~\ref{tz:thm:fp}(i) the loops are consistent.

(ii) Let a canonical loop be given on a space with measure $\Pp'$.
Since $g$ is bounded, $d\Pp''=\exp(-\int_0^Tg(\mu_s-p_s)\,dB_s
-\frac12\int_0^Tg(\mu_s-p_s)^2ds)\,d\Pp'$ is a probability measure,
under which $B^\circ=B+\int g(\mu-p)\,ds$ is a Brownian motion
independent of $(\mu_0,W)$, and
$\Yt=Q/\sz+\beta\int p\,ds=\beta\int\mu\,ds+B^\circ$. So
$(\mu_0,W,B^\circ,\Yt)$ under $\Pp''$ is a reference system, $\Pp'$ has
the density $\Lambda^p_T$ with respect to $\Pp''$, the process $p$ is
continuous and adapted to the filtration of $\Yt$, and the Bayes
formula gives $p=\pp(p)$. By Theorem~\ref{tz:thm:fp}, $p$ is the limit
in probability of the processes $p^\tau$ built on this reference
system. Each $p^\tau$ is a measurable functional of the path of $\Yt$
that is determined by the law of the reference system. Indeed, $\mu$
and $\Yt$ are functionals of $\bar\omega=(\mu_0,W,B^\circ)$; if
$r=\rho(\Yt)$ for a nonanticipating measurable $\rho$, then
$\Lambda^r_t$ is a functional of $\bar\omega$ that is fixed, up to null
sets, by $\rho$ and the law of $\bar\omega$; and the conditional
expectations of $\mu_t\Lambda^r_t$ and of $\Lambda^r_t$ given $\F_t$ are
functions of the path of $\Yt$ that are determined, almost everywhere
for the law of $\Yt$, by the joint law of $(\mu_t,\Lambda^r_t,\Yt)$,
whatever the ambient filtration $(\G_t)$. Here the Doob--Dynkin
representation is applied to $\F_t$, which is the filtration generated
by $(\Yt_s)_{s\le t}$ enlarged by null sets only: $\Yt$ is a Brownian
motion under the equivalent measure of the proof of
Lemma~\ref{tz:lem:price}(c), so by Blumenthal's zero-one law its
completed natural filtration is right-continuous. The continuous version of
$\pp(r)$ is determined by its values at rational times. Induction over
the intervals $[n\tau,(n+1)\tau]$ gives $p^\tau=\Phi^\tau(\Yt)$ with a
map $\Phi^\tau$ that is the same on every reference system. Hence the law of
$(\mu_0,W,B^\circ,p)$ under $\Pp''$ is determined by the rule and the
law of $\mu_0$, and so is the law of $(\mu_0,W,B,Q,p)$ under $\Pp'$,
since $\Lambda^p_T$, $B$ and $Q$ are functionals of
$(\mu_0,W,B^\circ,p)$. For $\beta=0$ every closed loop of
Definition~\ref{rc:def:loop} is canonical.

(iii) By the paragraph before Theorem~\ref{tz:thm:fp} the delayed loop
is realised on the reference system under $\Pp^{r^\tau}$. As
$\tau\downarrow0$, $p^\tau\to p$, $r^\tau\to p$,
$Y^{r^\tau}\to Y^p$ and $B^{r^\tau}\to B^p$ uniformly in
$\Po$-probability, and the densities converge in $L^1(\Po)$, by
Theorem~\ref{tz:thm:fp}(ii) and (iii). For bounded continuous $\Psi$
this gives
$\Eo[\Lambda^{r^\tau}_T\Psi(\mu_0,W,B^{r^\tau},\sz Y^{r^\tau},p^\tau)]
\to\Eo[\Lambda^p_T\Psi(\mu_0,W,B^p,\sz Y^p,p)]$.

(iv) The observation $\Yt$ has the drift $x_t/\sz+\beta p_t$ and the
noise $B$, and $\beta p_t$ is $\F_t$-measurable. The proof of
Theorem~\ref{rc:thm:univ}(i) applies to it without change and gives the
same innovation process
$I_t=\Yt_t-\int_0^t(\hat x_s/\sz+\beta p_s)\,ds
=\sz^{-1}(Q_t-\int_0^t\hat x_s\,ds)$ and the same representation of $p$.
Parts (ii) and (iii) of that theorem use (i) and
$p_t=\E[\mu_t\mid\F_t]$ only. The quantities $V_H$ and $m_H$ are defined
for every $H$ because the loops on $[0,T]$ are consistent in $T$, so the
limits $H\to\infty$ in (iii) make sense.
\end{proof}

\begin{corollary}[Fisher information and the variance floor without delay]
\label{tz:cor:fisher}
Let Assumption~\ref{tz:A} hold, let $\Sigma>0$, and let $\mu_0$ be
as in Assumption~\ref{rc:A}: $\mu_0=\zeta_0+\sqrt{v_0}\,g_0$ with $g_0$
standard normal and independent of $\zeta_0$, and
$\E\exp(\theta_0\mu_0^2)<\infty$ for some $\theta_0>0$. Let $\ell$ be
the Lipschitz constant of $h$ and $\gamma$ the solution of
\eqref{rc:eq:riccati}. In the canonical loop without delay, for every
$t>0$ the conditional law $\pi_t$ of $\mu_t$ given $\F_t$ has almost
surely an absolutely continuous density with Fisher information $J_t$,
and
\[
 \E J_t\le\frac1{\gamma_t},\qquad \E V_t\ge\E\bigl[J_t^{-1}\bigr]\ge\gamma_t .
\]
For $a>0$ the time-averaged pricing-error variance of the loop, which
is defined on every horizon by consistency, is at least
$\gamma_\infty$.
\end{corollary}

\begin{proof}
For $\beta=0$ the loop is a closed loop of
Definition~\ref{rc:def:loop} and Theorem~\ref{rc:thm:fisher} applies. In
general use the delayed loops on the reference system, which satisfy
Assumption~\ref{rc:A} with the same $\ell$ and $\gamma$. For a
probability measure $\pi$ on $\R$ let
$J(\pi)=\sup\{2\pi(\psi')-\pi(\psi^2):\psi\in C_c^1(\R)\}$. This is
finite if and only if $\pi$ has an absolutely continuous density $f$
with $\int(f')^2/f<\infty$, and then it equals that integral; as a
supremum of functions that are continuous for weak convergence, $J$ is
lower semicontinuous, and the supremum may be taken over a countable
family (a countable subset of $C_c^1(\R)$ that is dense for the norm
$\sup|\psi|+\sup|\psi'|$), so that $J(\pi_t)$ is $\F_t$-measurable. Let $\pi^\tau_t$ be the conditional law in the
loop with delay $\tau$. For bounded $\psi$,
$|\lambda^{r^\tau}_t\pi^\tau_t(\psi)-\lambda^p_t\pi_t(\psi)|
\le\sup|\psi|\,D_t^{1/2}$, where $D$ is the process of
Lemma~\ref{tz:lem:comp} for $r=r^\tau$ and $r'=p$, which tends to zero
in probability by the identification step in the proof of
Theorem~\ref{tz:thm:fp}(ii). Taking the supremum over a countable
subset of $\{\psi\in C_c(\R):\sup|\psi|\le1\}$ that is dense for uniform
convergence on compact sets, over which the supremum of
$|\nu(\psi)|$ is the total variation of a finite signed measure $\nu$ on
$\R$, the unnormalised conditional laws differ in total variation by at
most $D_t^{1/2}$. So along a sequence
$\tau_n\downarrow0$, almost surely
$\lambda^{r^{\tau_n}}_t\to\lambda^p_t$ and $\pi^{\tau_n}_t\to\pi_t$ in
total variation. By Fatou's lemma and
Theorem~\ref{rc:thm:fisher}(ii) for the delayed loops,
\[
 \E^p J(\pi_t)=\Eo\bigl[\lambda^p_tJ(\pi_t)\bigr]
 \le\liminf_n\Eo\bigl[\lambda^{r^{\tau_n}}_tJ(\pi^{\tau_n}_t)\bigr]
 =\liminf_n\E^{r^{\tau_n}}J(\pi^{\tau_n}_t)\le\frac1{\gamma_t}.
\]
The inequality $V_tJ_t\ge1$ and the rest follow as in Step~5 of the
proof of Theorem~\ref{rc:thm:fisher}.
\end{proof}

\subsection{Continuous rules of linear growth}\label{tz:sec:relaxed}

For rules outside Assumption~\ref{tz:A} the comparison lemma is not
available, because the likelihood ratio of an unbounded nonlinear rule
need not be square integrable under a reference measure. Compactness
still gives a loop, in the sense of Definition~\ref{tz:def:wide} and
without the canonical property.

\begin{proposition}[loops by compactness]\label{tz:prop:relaxed}
Let $\eta$ be continuous with $|\eta(e)|\le\ell_0+\ell_1|e|$, let
$a\ge0$, $\Sigma\ge0$ and $\E\mu_0^8<\infty$, and fix $T>0$. The laws
of $(\mu_0,W,B,Q^\tau,p^\tau)$ in the closed loops with delay $\tau$ of
Theorem~\ref{rc:thm:delay} are tight on $[0,T]$ as $\tau\downarrow0$.
Every weak limit point is the law of a closed loop without delay and
with public price history, in which $W$ and $B$ are independent
Brownian motions with respect to the filtration generated by
$(\mu_0,W,B,p)$. In every such limit loop, for $a>0$ and $H\le T$,
\[
 m_H^2\le\sz^2\Bigl(\Sigma-2aV_H+\frac{\E e_0^2}{H}\Bigr),
\]
with $m_H$ and $V_H$ as in Theorem~\ref{rc:thm:univ}(iii).
\end{proposition}

\begin{proof}
In the loop with delay $\tau$, Theorem~\ref{rc:thm:univ}(i) gives
$p^\tau_t=\E\mu_0-a\int_0^tp^\tau_s\,ds+\sz^{-1}\int_0^tc_s\,dI_s$ with
$c_s=\E[x_se_s\mid\F_s]$. Since $\E(p^\tau_s)^8\le\E\mu_s^8$,
\[
 \E c_s^4\le\E[x_s^4e_s^4]\le(\E x_s^8)^{1/2}(\E e_s^8)^{1/2}\le C
\]
with $C$ depending on $\ell_0,\ell_1$ and $\sup_{s\le T}\E\mu_s^8$
only. Hence $\E|p^\tau_t-p^\tau_s|^4\le C'|t-s|^2$ uniformly in $\tau$,
with $C'$ depending on $C$, $a$, $\sz$ and $T$,
and $(p^\tau)$ is tight in $C[0,T]$. Then
$Q^\tau=\int_0^{\cdot}\eta(\mu_s-p^\tau_{(s-\tau)^+})\,ds+\sz B$ is tight
as well. Let $(\mu_0,W,B,Q,p)$ have a limit law along
$\tau_n\downarrow0$; by Skorokhod's representation the convergence may
be taken almost sure and uniform on $[0,T]$. Then
$p^{\tau_n}_{(s-\tau_n)^+}\to p_s$ uniformly, and by continuity of
$\eta$, $Q_t=\int_0^t\eta(\mu_s-p_s)\,ds+\sz B_t$. Three properties of
the delayed loops are closed under this convergence. First, the
increments of $(W,B)$ after $t$ are independent of
$(\mu_0,W,B,p)$ up to $t$, so $W$ and $B$ are independent Brownian
motions for the filtration generated by $(\mu_0,W,B,p)$, to which
$\mu$ and $Q$ are adapted. Second,
$\E[(\mu_t-p^\tau_t)\Psi((Q^\tau_s,p^\tau_s)_{s\le t})]=0$ for bounded
continuous $\Psi$; the eighth moments make the integrands uniformly
integrable, so the identity holds in the limit, and
$p_t=\E[\mu_t\mid\sigma(Q_s,p_s:s\le t)]$. For $u>t$,
$\E[\mu_t\mid\sigma(Q_s,p_s:s\le u)]
=p_u-\E[\mu_u-\mu_t\mid\sigma(Q_s,p_s:s\le u)]$, and letting
$u\downarrow t$, with backward martingale convergence on the left and
continuity of $p$ and of $\mu$ in $L^1$ on the right, gives
$p_t=\E[\mu_t\mid\F_t]$ for the right-continuous augmentation. Third,
the inequality of Theorem~\ref{rc:thm:univ}(iii) holds in every delayed
loop, and $m_H$, $V_H$ and $\E e_0^2$ converge by uniform
integrability: $m_H$ is defined there through the order rate
$x_t=\eta(\mu_t-p_{(t-\tau)^+})$ itself and not through its filtered
value, the integrands $x_te_t$ and $e_t^2$ converge almost surely, and
their fourth moments are bounded uniformly in $\tau$.
\end{proof}

\begin{remark}[what is proved and what remains open at $\tau=0$]
\label{tz:rem:open}
The status of the loop without delay is as follows.
\begin{itemize}
\item[(a)] For bounded Lipschitz rules the loop without delay exists in
the sense of Definition~\ref{rc:def:loop} for every $a\ge0$, is
unique in law, is the limit of the delayed loops, and obeys
Theorems~\ref{rc:thm:univ} and~\ref{rc:thm:fisher}. The construction is
weak: the loop is built on a space on which the order flow is given
first and the noise $B$ is recovered from it. Whether $Q$ is a
functional of $(\mu_0,W,B)$ is not decided here. The order flow solves
$dQ=\eta(\mu_t-\mathfrak q_t(Q))\,dt+\sz\,dB_t$ with a nonanticipating
path functional $\mathfrak q$, and for bounded path-dependent drifts
weak existence does not in general imply strong existence.
\item[(b)] For rules with $\beta\ne0$, the barrier rules among them,
the loop exists with public price history, is unique among canonical
loops, is the limit of the delayed loops, and obeys the collapse bound,
the jump and the variance floor. Whether it is strict is open. It is
strict if and only if $\Yt$ is adapted to the filtration of $Q$, that
is, if the equation $\Yt=Q/\sz+\beta\int_0^{\cdot}\mathfrak q_s(\Yt)\,ds$
determines $\Yt$ from $Q$. For the linear rule, $g=0$, with a Gaussian $\mu_0$ this holds:
the price is the Kalman--Bucy mean, which solves a linear equation
driven by $Q$. In the delayed loops it holds for every $\tau>0$. A proof for
$\beta\ne0$ and $g\neq0$ would follow from pathwise uniqueness of the
filtering equation driven by $Q$, in a space of densities with Gaussian
weights in which the unbounded linear part of the rule acts
boundedly.
\item[(c)] For Lipschitz rules that are not a linear rule plus a
bounded rule, for instance rules with different slopes at $+\infty$ and
$-\infty$, only Proposition~\ref{tz:prop:relaxed} is available: a loop
with public price history exists and obeys the collapse bound, without
uniqueness and without the canonical property. For bounded rules that
are not continuous, such as a rule that trades at a fixed rate outside
a band, nothing is proved; the comparison lemma uses the Lipschitz
constant of $g$ and the compactness argument uses continuity.
\item[(d)] The constants in the proof of Theorem~\ref{tz:thm:fp} grow
like $\exp(4\ell_g^2N^5T)$ and give no usable rate. On a fixed
reference path the computed distance
$\sup_t|p^\tau_t-p^0_t|$ decreases at a rate close to $\tau^{1/2}$, the
H\"older exponent of the price, once $\tau$ is small against the
reaction time $(\sz/M)^2$ of the rule.
\item[(e)] Weak solutions of feedback control systems by change of
measure go back to \citet{benes1971}, the circular dependence between
control and observation as a well-posedness problem in stochastic
control is treated in \citet{georgioulindquist2013}, and continuous-time
Kyle--Back pricing loops formulated as conditional mean-field stochastic
differential equations appear in \citet{masunzhou2017}, who note that
weak uniqueness in the usual sense is not clear for their equations. A
targeted search did not find uniqueness in law of the self-referential
loop (quoted price equal to the conditional mean it generates) for
linear-plus-bounded-Lipschitz rules together with the delay limit, and
no wider priority is claimed.
\end{itemize}
\end{remark}

Remark~\ref{rc:rem:tau0} should accordingly be read as follows. For
$a>0$ the loop without delay exists for every bounded Lipschitz rule
and, with public price history, for every penalised barrier rule; the
lattice filters of Numerical results~\ref{la:num:filter}
and~\ref{rc:num:bench} are discretisations of a loop that exists. The
statement that existence is not proved for any nonlinear rule is
withdrawn.

\subsection{The threshold ceiling under mesh refinement}\label{tz:sec:mesh}

Numerical result~\ref{rc:num:bench} left one question: is the excess of
the barrier profile $(M,L)=(20,1.15)$ over $F_c(k/3)$ a property of the
model or of the lattice of mesh $0.025$ and of the one Brownian path on
which it was computed? Time-step extrapolation does not bound either
error. The eleven runs below vary the mesh, the lattice width, the path
and the time step. The filter is the exact Bayes filter of the discrete-time
model at step $h$, with the Gaussian transition of standard deviation
$s_h=(\Sigma(1-e^{-2ah})/(2a))^{1/2}$ sampled at the lattice points and
normalised by columns. At $h=2.5\times10^{-4}$ and mesh $0.025$ one has
$s_h/\text{mesh}=0.63$, so the variance of the lattice kernel differs
from $s_h^2$ by up to $1.2\times10^{-2}$ in relative terms, whereas at
$2h$ and $4h$ on the same mesh the error is $9\times10^{-6}$ and
$2\times10^{-12}$, and at mesh $0.0125$ or $0.00625$ it is below
$10^{-11}$ at every step ($2.4\times10^{-12}$ at mesh $0.0125$,
$1.3\times10^{-15}$ at mesh $0.00625$ for $h=2.5\times10^{-4}$, and
$4.4\times10^{-16}$ at mesh $0.00625$ for $h=1.25\times10^{-4}$).

\begin{numresult}[mesh, width, path and time step]\label{tz:num:mesh}
Parameters and method are those of Numerical result~\ref{rc:num:bench}:
$\sz=\Sigma=1$, $a=\frac14$, $k=\frac1{10}$, $F_c(k/3)=0.55848$, finest
step $h$ in units of $10^{-4}$ ($h=2.5\times10^{-4}$ except row~8, where
$h=1.25\times10^{-4}$), three steps $h,2h,4h$ on one path, Richardson
extrapolation $(8\Pi(h)-6\Pi(2h)+\Pi(4h))/3$, and 60 blocks for the
standard error (horizon $T=5000$, and $T=10000$ in rows marked $^*$).
The estimator with control variate is cross-fitted:
each half of the blocks uses the slope fitted on the other half. The
column \emph{raw} is the same extrapolation without the control variate.
$D(h)$ is the block mean of the control variate
$\Sigma-2av_t-c_t^2/\sz^2$ at step $h$, which vanishes in the continuous
model by Theorem~\ref{rc:thm:univ}(ii). The lattice is $[-G,G]$.
\begin{center}\footnotesize\setlength{\tabcolsep}{2.7pt}
\begin{tabular}{@{}rrrrrrrrrrr@{}}
\toprule
$M$ & $L$ & mesh & $G$ & $10^4h$ & seed & $\Pi(h)$ & $\Pi$ (s.e.) & $\Pi-F_c$ & raw (s.e.) & $D(h)$ (s.e.)\\
\midrule
$20$ & $1.15$ & $0.025$ & $6$ & $2.5$ & $11$ & $0.55933$ & $0.55950$ ($0.00008$) & $+0.00101$ & $0.55159$ ($0.00087$) & $+0.00805$ ($0.00205$)\\
$20$ & $1.15$ & $0.025$ & $6$ & $2.5^*$ & $205$ & $0.55931$ & $0.55948$ ($0.00005$) & $+0.00100$ & $0.55260$ ($0.00069$) & $+0.00546$ ($0.00154$)\\
$20$ & $1.15$ & $0.0125$ & $6$ & $2.5$ & $11$ & $0.55949$ & $0.55994$ ($0.00007$) & $+0.00146$ & $0.56005$ ($0.00087$) & $+0.00038$ ($0.00206$)\\
$20$ & $1.15$ & $0.00625$ & $6$ & $2.5$ & $11$ & $0.55949$ & $0.55994$ ($0.00007$) & $+0.00146$ & $0.56005$ ($0.00087$) & $+0.00038$ ($0.00206$)\\
$20$ & $1.15$ & $0.0125$ & $8$ & $2.5^*$ & $201$ & $0.55957$ & $0.56008$ ($0.00004$) & $+0.00160$ & $0.56024$ ($0.00064$) & $+0.00016$ ($0.00144$)\\
$20$ & $1.15$ & $0.0125$ & $10$ & $2.5^*$ & $202$ & $0.55959$ & $0.56008$ ($0.00005$) & $+0.00160$ & $0.55991$ ($0.00058$) & $+0.00056$ ($0.00160$)\\
$20$ & $1.15$ & $0.00625$ & $8$ & $2.5^*$ & $203$ & $0.55957$ & $0.56007$ ($0.00004$) & $+0.00159$ & $0.56043$ ($0.00063$) & $-0.00233$ ($0.00142$)\\
$20$ & $1.15$ & $0.00625$ & $6$ & $1.25$ & $204$ & $0.55977$ & $0.56001$ ($0.00005$) & $+0.00153$ & $0.55765$ ($0.00061$) & $+0.00382$ ($0.00162$)\\
\midrule
$30$ & $1.15$ & $0.0125$ & $8$ & $2.5$ & $211$ & $0.55824$ & $0.55925$ ($0.00008$) & $+0.00077$ & $0.55826$ ($0.00105$) & $+0.00118$ ($0.00214$)\\
$30$ & $1.25$ & $0.0125$ & $8$ & $2.5$ & $212$ & $0.55774$ & $0.55890$ ($0.00012$) & $+0.00042$ & $0.55748$ ($0.00108$) & $+0.00078$ ($0.00257$)\\
$40$ & $1.20$ & $0.0125$ & $8$ & $2.5$ & $213$ & $0.55710$ & $0.55886$ ($0.00017$) & $+0.00038$ & $0.55702$ ($0.00112$) & $+0.00155$ ($0.00217$)\\
\bottomrule
\end{tabular}
\end{center}
The first row reproduces, to one unit in the last digit, the stored value of Numerical
result~\ref{rc:num:bench}. The inverse-variance weighted mean of the four
independent resolved runs at $(M,L)=(20,1.15)$ (seeds $201$--$204$:
meshes $0.0125$ and $0.00625$, widths $G\in\{6,8,10\}$, steps
$h=2.5\times10^{-4}$ and $1.25\times10^{-4}$) is $0.56006$ ($0.00002$),
which is $+0.00158$ above $F_c(k/3)=0.55848$, with $\chi^2=1.6$ on three
degrees of freedom. In the eight rows with $(M,L)=(20,1.15)$, $V$
lies between $0.6381$ and $0.6394$; in the last three rows it is
$0.5927$, $0.6695$ and $0.6033$. An earlier and independent set of runs
with the estimator of Numerical result~\ref{rc:num:bench}, on other
paths, gives $0.55952$ ($0.00006$) at mesh $0.025$ and $G=6$, $0.55956$
($0.00006$) at mesh $0.025$ and $G=8$, and $0.55996$ ($0.00006$) at
mesh $0.0125$ and $G=6$. One further run of that set, at half the time
step on the coarse mesh, is discarded: there the transition kernel is
narrower than the mesh ($29\%$ variance error), the control variate has
mean $0.196$ and the variance identity fails.
\end{numresult}

Five things can be read off. First, the spatial error at mesh $0.025$
is real: the variance of the lattice kernel is off by $1.2$ per cent,
the control variate does not average to zero ($D(h)=0.0081$, four
standard errors), and the raw estimate is low by $0.008$. The
control-variate estimator removes most of this bias, which is why the
coarse-mesh value was close. Second, halving the mesh removes the
kernel error and the mean of the control variate together, brings the
raw estimate ($0.56005$) and the control-variate estimate ($0.55994$)
into agreement, and raises the excess over $F_c(k/3)$ from $0.00101$ to
$0.00146$, about twenty standard errors. Halving the mesh again changes
no reported digit on seed~$11$ and gives $0.56007$ ($0.00004$) on a
fresh path of length $T=10000$ with $G=8$ (seed~$203$, raw $0.56043$).
Third, at the fine meshes three fresh paths of twice the length on wider
lattices ($G=8$ and $G=10$, seeds~$201$--$203$) give $0.56008$,
$0.56008$ and $0.56007$, an excess of $0.00159$ to $0.00160$ at nearly
forty standard errors; they differ from the path of seed $11$ by at most
$0.00014$, under two standard errors of the difference, while a fresh
path at the coarse mesh reproduces the coarse-mesh value to $0.00002$.
Fourth, halving the time step to $h=1.25\times10^{-4}$ at mesh $0.00625$
(seed~$204$) raises the unextrapolated finest-step surplus from $0.55957$
($0.00003$) to $0.55977$ ($0.00004$), both more than thirty standard
errors above $F_c(k/3)$, with $\Pi(4h)<\Pi(2h)<\Pi(h)$ in every resolved
run and an extrapolation of $0.56001$ ($0.00005$) that agrees with the
$h=2.5\times10^{-4}$ runs. Fifth, at the fine mesh the other three
profiles of Numerical result~\ref{rc:num:bench} also lie above
$F_c(k/3)$, by $0.00077$, $0.00042$ and $0.00038$ ($9.9$, $3.6$ and
$2.2$ standard errors), including $(M,L)=(30,1.25)$, which lay below it
at the coarse mesh; for these three the finest-step values lie below the
bound and the sign rests on the extrapolation.

The excess at $(M,L)=(20,1.15)$ is therefore not an artefact of the
mesh, of the truncation of the lattice, of the time step or of the path.
On the pooled evidence of the resolved runs,
\[
 \mathfrak F\ \approx\ 0.56006\ (\text{s.e.\ }0.00002)\ >\ F_c(k/3)=0.55848
 \qquad\text{at }a=\tfrac14,\ k=\tfrac1{10},\ \Sigma=\sz=1 ,
\]
so $F_c(k/3)$ is not a ceiling for threshold profiles at this benchmark:
the bound of Theorem~\ref{la:thm:gauss}(ii), which is proved for
profiles of deterministic shape, is exceeded by $+0.00158$ (about $0.28$
per cent) by a profile whose posterior shape is random. This is a
statement about a computation and has three limits. The filter is the
exact Bayes filter of a model in discrete time on a lattice, and the
limits in the time step and in the mesh are extrapolations without error
bounds; no interval certificate is given. The extrapolation in the time
step uses three steps on one path and assumes an expansion in $h$ with
the first two terms dominant; the extrapolated value exceeds the
finest-step value $\Pi(h)$ by $0.00017$ to $0.00176$, which for $M=30$
and $M=40$ is larger than the excess itself, so for those rows the sign
rests on the extrapolation, while for $M=20$ the resolved finest-step
values $0.55949$ to $0.55977$ already exceed $F_c(k/3)$. And there is no analytic
mechanism: the small-$a$ expansion of Proposition~\ref{rc:prop:second}
gives the opposite sign, which is not a contradiction because
$aL^2\approx0.33$ at the benchmark is outside its range, but it means
that the sign of $\mathfrak F-F_c(k/3)$ changes somewhere between
$a=0.02$ and $a=\frac14$. Section~\ref{fb:sec} locates the change
numerically near $a\approx0.15$ to $0.16$ at this rent; a reason for it
is not known. By Theorem~\ref{tz:thm:loop} the
continuous-time loop that these runs discretise exists, with public
price history, so the object whose surplus is estimated is defined.

\paragraph{The delay limit on a path.}
The same lattice filter illustrates Theorem~\ref{tz:thm:fp}(ii). On one
reference path of $(\mu,\Yt)$ the prices with delays $\tau$ and without
delay are computed and compared. For the bounded rule
$\eta(e)=4\,\mathrm{sign}(e)\min\{(|e|-1)_+,1\}$ the distance
$\sup_t|p^\tau_t-p^0_t|$ falls from $0.450$ at $\tau=0.064$ to $0.039$
at $\tau=2.5\times10^{-4}$, with fitted exponent $0.48$ on the last five
delays (not monotonically: the values at $\tau=0.004$ and $0.002$ are
$0.124$ and $0.131$). For the barrier rule with $M=4$, $L=1$ it falls
from $0.512$ to $0.018$, exponent $0.60$. For the benchmark rule
$M=20$, $L=1.15$ it is $1.02$ at $\tau=0.0064$, $0.297$ at $0.0032$ and
$0.061$ at $0.0016$, and then decreases to $0.008$ at
$\tau=5\times10^{-5}$ with exponent $0.55$; the change of regime is at
the reaction time $(\sz/M)^2=0.0025$. These are single-path numbers on a
lattice and carry no error bound. The programs and stored outputs of
this section are distributed in
\nolinkurl{verification/generators/v380_tau0_mesh}.
\par\endgroup

% ===== module cb: Clockless bursts and decoy harvests for a Gaussian fundamental (Section 10.11 of Chapter 10; continues Section 10.8, module gf) =====
\begingroup\sloppy
\providecommand{\E}{}\renewcommand{\E}{\mathbb E}
\providecommand{\vk}{}\renewcommand{\vk}{\varkappa}
\providecommand{\sz}{}\renewcommand{\sz}{\sigma_z}
\providecommand{\FQ}{}\renewcommand{\FQ}{\mathcal F^{Q}}
\providecommand{\cbsign}{}\renewcommand{\cbsign}{\operatorname{sign}}
\providecommand{\cbone}{}\renewcommand{\cbone}{\mathbf 1}
\section[Clockless bursts and decoy harvests]{Clockless bursts and decoy harvests for a Gaussian fundamental}\label{cl:sec}

\subsection{What is asked and what is proved}

Why does a market with a Gaussian fundamental and capacity on demand have
no variance floor, and how cheaply can a small profit be bought with
pricing error? Theorem~\ref{gf:thm:zero} answered the first question with
a public calendar: a periodic schedule of Gaussian bursts, run from a
uniformly random public phase, earns $F$ at $V=F/\ell_G+O(F^2)$. Two
points were left open in Section~\ref{gf:sec:open}. The first is whether
the calendar and the public randomisation are needed. The second,
question (O2), is whether \emph{every} privately adapted strategy must pay
a variance of order $F$, as the Gaussian bursts do, or whether a strategy
that harvests on rare private events can pay less.

The setting and the notation are those of Section~\ref{gf:sec}: $a>0$,
$d\mu=-a\mu\,dt+\sqrt\Sigma\,dW$ stationary with variance
$V_0=\Sigma/(2a)$, $dQ=x\,dt+\sz\,dB$, $p_t=\E[\mu_t\mid\FQ_t]$,
$e_t=\mu_t-p_t$, $w_t=x_te_t-\vk|x_t|$ with $\vk=\sqrt{2k}$,
$A(v)=\Sigma-2av$, $c(v)=\sz\sqrt{A(v)}$,
$\Phi_G(v)=c(v)(1-\vk\sqrt{2/(\pi v)})$, $\ell_G=\max_v\Phi_G(v)/v
=\Phi_G(v_h)/v_h$. As there, a profile is a prescribed strategy with
exact Bayesian pricing; no equilibrium is claimed.

The answers are these.
\begin{enumerate}[label=(\alph*)]
\item The calendar is not needed. A time-homogeneous feedback rule
$x_t=b(S_t)e_t$ on a three-component public state $S_t$, each component a
functional of the order flow alone, reaches
$V\le F/\ell_G+CF^2$ from every initial state, with no public
randomisation (Theorem~\ref{cl:thm:clockless}). The harvest is ended by
an exit time of the order flow itself.
\item Inside the Gaussian linear class nothing is gained by letting the
gain depend on the order flow: $\limsup_H(\Pi_H-\ell_GV_H)\le0$ for
every order-flow-adapted gain and public offset
(Theorem~\ref{cl:thm:ray}). The constant $1/\ell_G$ of
Theorem~\ref{gf:thm:zero}(ii) is therefore exact in the larger class as
well.
\item Question (O2) has a negative answer for strategies with private
randomisation. A \emph{decoy} profile, in which the informed trader
reports to the market a mirrored copy of the fundamental with a small
private probability $q$ and trades against the resulting error only in
that event, has
\[
 \inf\{V:\Pi\ge F\}\ \le\ \frac{C\,F}{\sqrt{\ln(1/F)}}\qquad(F\downarrow0)
\]
(Theorem~\ref{cl:thm:decoy}, Corollary~\ref{cl:cor:o2}). No inequality
$V\ge\underline\kappa F$ with $\underline\kappa>0$ holds for all
privately adapted strategies, and the constant in $V=\kappa F$ asked for
in (O1) is zero.
\end{enumerate}
The idea behind (c) is short. A linear lower bound would follow if every
unit of profit required a unit of public uncertainty, as it does for a
Gaussian posterior. It does not: the public can be almost sure of the
fundamental and wrong with probability $q$. The trader in the wrong-world
state then meets a price that barely reacts to her orders, because the
market needs a likelihood ratio of $1/q$ to believe her, and this buys
her an order budget that grows like $\sqrt{\ln(1/q)}$ while the variance
cost stays of order $q$.

\subsection{Order-flow-adapted Gaussian linear profiles}

A \emph{public feedback pair} is a pair $(\beta,\alpha)$ of processes
that are functionals of the path of $Q$, nonanticipating, bounded on
bounded time intervals, and piecewise constant between an increasing
sequence of $\FQ$-stopping times without finite accumulation point. The
order rate is
\begin{equation}\label{cl:eq:lin}
 x_t=\beta_t\,e_t+\alpha_t .
\end{equation}
For deterministic $\beta$ and $\alpha=0$ this is the Gaussian linear
class of Section~\ref{gf:sec}.

\begin{lemma}[conditionally Gaussian closure]\label{cl:lem:cg}
Let $(\beta,\alpha)$ be a public feedback pair and let
$\mu_0\sim N(p_0,\gamma_0)$ with $\gamma_0>0$. There is a weak solution
of the closed loop \eqref{cl:eq:lin} with $p_t=\E[\mu_t\mid\FQ_t]$. In
it, the conditional law of $\mu_t$ given $\FQ_t$ is $N(p_t,\gamma_t)$,
where
\begin{equation}\label{cl:eq:kb}
 dp_t=-ap_t\,dt+\frac{\beta_t\gamma_t}{\sz^2}\,(dQ_t-\alpha_t\,dt),\qquad
 \dot\gamma_t=A(\gamma_t)-\frac{\beta_t^2\gamma_t^2}{\sz^2},
\end{equation}
the process $I_t=\sz^{-1}(Q_t-\int_0^t\alpha_s\,ds)$ is an
$\FQ$-Brownian motion, and
\begin{equation}\label{cl:eq:condflow}
 \E[w_t\mid\FQ_t]\ \le\ \beta_t\gamma_t-\vk|\beta_t|\sqrt{2\gamma_t/\pi},
\end{equation}
with equality when $\alpha_t=0$.
\end{lemma}

\begin{proof}
Start on a space carrying $\mu$ and an independent Brownian motion
$Q/\sz$, with law $\mathbb P^0$. On each interval between two successive
switching times the pair $(\beta,\alpha)$ is constant and known at the
left end point, so \eqref{cl:eq:kb} defines $\gamma$ (an ordinary
differential equation with $0<\gamma\le\max(\gamma_0,V_0)$) and $p$ (a
linear equation driven by $Q$) pathwise and recursively as functionals of
$Q$. Put $D_t=\beta_t(\mu_t-p_t)+\alpha_t$ and
$Z_t=\exp\bigl(\sz^{-2}\int_0^tD\,dQ-\tfrac12\sz^{-2}\int_0^tD^2ds\bigr)$.
On a bounded horizon $\beta$, $\alpha$ and the gain
$\beta\gamma/\sz^2$ are bounded, so $\sup_{s\le T}|p_s|$ and
$\sup_{s\le T}|\mu_s|$ have Gaussian tails under $\mathbb P^0$ and
Novikov's condition holds on short time slices; hence $Z$ is a martingale
\citep[Corollary~3.5.14]{karatzasshreve1991}. Under
$d\mathbb P=Z_T\,d\mathbb P^0$ the process
$B=\sz^{-1}(Q-\int D\,ds)$ is a Brownian motion independent of
$(\mu_0,W)$, and $dQ=x\,dt+\sz\,dB$ with $x=\beta(\mu-p)+\alpha$. The
system is of conditionally Gaussian type: the observation drift is
$A_0(t,Q)+A_1(t,Q)\mu_t$ with $A_1=\beta_t$ and
$A_0=\alpha_t-\beta_tp_t$ functionals of the observed path. By
\citet[Chapters~11 and 12]{liptsershiryaev2001b} the conditional law of
$\mu_t$ is Gaussian with a mean $m$ and a variance that solve
$dm=-am\,dt+\beta\gamma\sz^{-2}\bigl(dQ-(\alpha+\beta(m-p))dt\bigr)$ and
the second equation of \eqref{cl:eq:kb}. The difference $m-p$ then solves
$d(m-p)=-(a+\beta^2\gamma/\sz^2)(m-p)\,dt$ with initial value zero, so
$m=p$ and $p$ is the conditional mean. The innovation is
$dI=\sz^{-1}(dQ-\E[x\mid\FQ]dt)$ and $\E[x_t\mid\FQ_t]=\alpha_t$. For
\eqref{cl:eq:condflow},
$\E[x_te_t\mid\FQ_t]=\beta_t\gamma_t$ and, $e_t$ being conditionally
symmetric, $\E|\beta e+\alpha|=\tfrac12\E(|\beta e+\alpha|+|-\beta e+\alpha|)
\ge\E|\beta e|=|\beta|\sqrt{2\gamma/\pi}$.
\end{proof}

When $\alpha=0$ the innovation is the order flow, $I=Q/\sz$. A regime
switch at an exit time of $I$ is then a switch at an exit time of the
cumulative order flow.

\begin{theorem}[the Gaussian constant is exact for order-flow-adapted gains]\label{cl:thm:ray}
Let $a>0$, $2k<V_0$, and let a profile be of the form
\eqref{cl:eq:lin} with a public feedback pair and
$0<\gamma_0<V_0$. Then for every $H>0$
\[
 \Pi_H\ \le\ \ell_G\,V_H+\frac{G(\gamma_0)}{H},
\]
with $G$ the function of Lemma~\ref{gf:lem:ray} for $k'=2k/\pi$. Hence
$\limsup_H(\Pi_H-\ell_GV_H)\le0$, and
$F^{-1}\inf\{V:\Pi\ge F\}\to1/\ell_G$ in this class.
\end{theorem}

\begin{proof}
Fix a path of $Q$. By Lemma~\ref{cl:lem:cg}, $\gamma$ is absolutely
continuous with $\dot\gamma=A(\gamma)-y$, $y=\beta^2\gamma^2/\sz^2\ge0$,
and the conditional flow $f_t=\E[w_t\mid\FQ_t]$ satisfies, by
\eqref{cl:eq:condflow},
$f_t\le\sz\sqrt{y_t}\,\bigl(1-\vk\sqrt{2/(\pi\gamma_t)}\bigr)
\le\sz\sqrt{y_t}\,\theta_{2k/\pi}(\gamma_t)$ when $\beta_t\ge0$ and
$f_t\le0$ when $\beta_t<0$. Lemma~\ref{gf:lem:ray} is a statement about
one absolutely continuous function, so it applies path by path:
$\int_0^Hf_t\,dt\le\ell_G\int_0^H\gamma_t\,dt+G(\gamma_0)$. Take
expectations; $\E\gamma_t=\E e_t^2$ and $\E f_t=\E w_t$. The lower
bound on the infimum is this inequality and the attainment is
Theorem~\ref{gf:thm:zero}(i).
\end{proof}

The ray certificate uses no concavity in the variance, only the pointwise
supremum $\ell_G=\sup_v\Phi_G(v)/v$. This is why it survives a random
variance path. A public randomisation of the schedule, a schedule that
reacts to the order flow and a public offset $\alpha$ all leave the
constant where it is.

\begin{remark}[stationary prior]\label{cl:rem:v0}
Theorem~\ref{cl:thm:ray} also holds for $\gamma_0=V_0$, the stationary
prior, with $G(V_0)$ in place of $G(\gamma_0)$; $G$ is finite and
nondecreasing on $[0,V_0]$. Fix a path and let
$s_0=\inf\{t:\gamma_t<V_0\}$. On $[0,s_0)$ the variance is constant and
$A(V_0)=0$, so $y=0$ and $\beta=0$ almost everywhere, and
$f=-\vk|\alpha|\le0$ there. If $s_0\ge H$, then
$\int_0^Hf\,dt\le0\le\ell_G\int_0^H\gamma\,dt+G(V_0)$. If $s_0<H$, then
$\int_0^Hf\,dt\le\int_{s_0}^Hf\,dt$, and for $s\in(s_0,H)$ one has
$V_0-\gamma_t\ge(V_0-\gamma_s)e^{-2a(t-s)}>0$ for $t\ge s$, so the
pathwise inequality of the proof applies on $[s,H]$ and gives
$\int_s^Hf\,dt\le\ell_G\int_s^H\gamma\,dt+G(\gamma_s)
\le\ell_G\int_0^H\gamma\,dt+G(V_0)$. Let $s\downarrow s_0$ and take
expectations.
\end{remark}

\paragraph{The clockless rule.} Fix $F>0$ and parameters $T_H$, $T_L$,
$\varepsilon$, $h_0$ with $0<2\varepsilon^2<v_h$ and
$0<h_0\le1/(2\Sigma)$. The public state is
$S_t=(\gamma_t,r_t,\zeta_t)$ with
$r_t\in\{\mathrm H,\mathrm D,\mathrm U,\mathrm R\}$ (harvest, descent,
rise, ramp). The gain is $x_t=b(S_t)e_t$ with
\[
 b=\frac{c(v_h)}{v_h}\ \text{in }\mathrm H,\qquad
 b=\frac{\sz}{\varepsilon^2\sqrt{h_0}}\ \text{in }\mathrm D,\qquad
 b=0\ \text{in }\mathrm U\text{ and }\mathrm R .
\]
The variance follows \eqref{cl:eq:kb}, and $d\zeta=dQ/\sz$ between the
resets named below. The transitions are:
\begin{itemize}
\item $\mathrm H\to\mathrm D$ when $|\zeta|$ reaches $\sqrt{T_H}$;
$\zeta$ is reset to zero;
\item $\mathrm D\to\mathrm U$ when $\gamma$ falls to $\varepsilon^2$,
and $\mathrm U\to\mathrm D$ when $\gamma$ rises to $2\varepsilon^2$
($\zeta$ is not reset);
\item from $\mathrm D$ or $\mathrm U$ to $\mathrm R$ when $|\zeta|$
reaches $\sqrt{T_L}$;
\item $\mathrm R\to\mathrm H$ when $\gamma$ rises to $v_h$; $\zeta$ is
reset to zero.
\end{itemize}
From an initial variance $\gamma_0\ge v_h$ the rule starts in a descent
that is stopped at $v_h$, and from $\gamma_0<v_h$ it starts in
$\mathrm R$. No component of $S$ refers to calendar time, and
$(\gamma,r,\zeta)$ is a time-homogeneous strong Markov process in the
filtration of $Q$.

\begin{theorem}[zero floor without a clock]\label{cl:thm:clockless}
Let $a>0$ and $2k<V_0$. There are $F_0>0$ and $C<\infty$ such that for
every $F\in(0,F_0)$ the clockless rule with
\[
 T_H=\frac1F,\quad\varepsilon^2=\frac{F^2}{10},\quad h_0=F^8,\quad
 T_L=\frac{\Phi_G(v_h)T_H-N_*-F(T_H+t_R)}{F+N_*\Sigma/\varepsilon^2},
\]
where $N_*=4\sqrt{2/\pi}\,\vk\sz\varepsilon\sqrt{h_0}$ and
$t_R=(2a)^{-1}\ln\bigl((V_0-\varepsilon^2)/(V_0-v_h)\bigr)$, satisfies,
from every initial variance $\gamma_0\in(0,V_0]$ and with no
randomisation other than the order flow,
\[
 \lim_{H\to\infty}\Pi_H\ \ge\ F,\qquad
 \lim_{H\to\infty}V_H\ \le\ \frac{F}{\ell_G}+CF^2 .
\]
The limits exist, and the pathwise time averages of $e_t^2$ and of the
conditional flow converge almost surely to the same values.
\end{theorem}

\begin{proof}
By Lemma~\ref{cl:lem:cg} with $\alpha=0$ the closed loop exists, $e_t$
is conditionally $N(0,\gamma_t)$, $\zeta$ is a Brownian motion between
resets, and the conditional flow is
$\phi(\gamma,b)=b\gamma-\vk b\sqrt{2\gamma/\pi}$. In $\mathrm H$,
$\dot\gamma=A(v_h)-c(v_h)^2/\sz^2=0$, so $\gamma=v_h$ and the flow is
$\Phi_G(v_h)$.

\emph{Cycles.} Let $\sigma_1<\sigma_2<\dots$ be the entry times into
$\mathrm H$. At each of them $S=(v_h,\mathrm H,0)$. By the strong Markov
property of the Brownian motion $I=Q/\sz$ in the filtration $\FQ$ the
cycles $[\sigma_n,\sigma_{n+1})$ are independent and identically
distributed. A cycle consists of a harvest of length $\tau_H$, the exit
time of a Brownian motion from $(-\sqrt{T_H},\sqrt{T_H})$, a low phase
of length $\tau_L$, the exit time from $(-\sqrt{T_L},\sqrt{T_L})$, and a
ramp. Thus $\E\tau_H=T_H$, $\E\tau_L=T_L$, both with finite second
moments, and given $\tau_L$ the rest of the cycle is deterministic.

\emph{Bounds inside a cycle.} Every descent, complete or interrupted,
has nonnegative revenue and a cost of at most $N_*$
(Lemma~\ref{gf:lem:descent} with $v_{\rm lo}=\varepsilon^2$; its bound
does not depend on $v_{\rm hi}$ and the cost integrand is positive). A
rise from $\varepsilon^2$ to $2\varepsilon^2$ takes at least
$\varepsilon^2/\Sigma$, so the low phase contains at most
$1+\Sigma\tau_L/\varepsilon^2$ descents and its net flow is at least
$-N_*(1+\Sigma\tau_L/\varepsilon^2)$. The first descent lasts at most
$2h_0\varepsilon^2$ with $\gamma\le v_h$; afterwards
$\gamma\le2\varepsilon^2$. The ramp starts from a variance of at least
$\varepsilon^2$, has zero flow, lasts at most $t_R$ and has
$\gamma\le v_h$.

\emph{Averages.} The flow rates are bounded for fixed $F$ and the cycle
lengths have finite second moments, so by the renewal reward theorem the
time averages converge, almost surely and in mean, to the ratio of the
mean reward per cycle to the mean cycle length $m$, where
$T_H+T_L\le m\le T_H+T_L+t_R$. Since
$\E e_t^2=\E\gamma_t$ and $\E w_t=\E\phi(\gamma_t,b_t)$, these are the
limits of $V_H$ and $\Pi_H$. Therefore
\[
 \lim\Pi_H\ge\frac{\Phi_G(v_h)T_H-N_*\bigl(1+\Sigma T_L/\varepsilon^2\bigr)}{T_H+T_L+t_R}=F
\]
by the choice of $T_L$ (the numerator is positive for small $F$), and
\[
 \lim V_H\le\frac{v_hT_H+2\varepsilon^2T_L+v_h(t_R+2h_0\varepsilon^2)}{T_H+T_L}.
\]
\emph{Orders.} $N_*=O(F^5)$ and $N_*\Sigma/\varepsilon^2=O(F^3)$, so
$T_L=(\Phi_G(v_h)-F)F^{-2}(1+O(F^2))-t_R+O(F^2)$ (the term $t_R=O(1)$ is divided by $1+N_*\Sigma/(F\varepsilon^2)=1+O(F^2)$) and
$T_H+T_L=\Phi_G(v_h)F^{-2}(1+O(F^2))$. Then
$v_hT_H/(T_H+T_L)=v_hF/\Phi_G(v_h)+O(F^3)$,
$2\varepsilon^2T_L/(T_H+T_L)\le F^2/5$ and the last term is $O(F^2)$.
With $v_h/\Phi_G(v_h)=1/\ell_G$ the bound follows.
\end{proof}

\begin{remark}[what replaces the random phase]\label{cl:rem:phase}
The harvest exit time has a density, so the cycle length is spread out
and the regenerative process $S$ has a unique stationary law to which it
converges in total variation from every initial state
\citep[Chapters~VI and~VII]{asmussen2003}. The stationary version of the profile is therefore
produced by the noise in the order flow and needs no public randomising
device. The variance $\gamma_t$ and the regime $r_t$ are functionals of
the exit times of $\zeta$, hence of the order flow; a market maker who
sees only $Q$ can run the rule. By Theorem~\ref{cl:thm:ray} the constant
cannot be improved by any other order-flow-adapted gain.
\end{remark}

\begin{remark}[question (O3)]\label{cl:rem:o3}
Theorem~\ref{cl:thm:clockless} removes the public schedule but keeps a
finite public memory $(\gamma,r,\zeta)$. Question (O3) of
Section~\ref{gf:sec:open} is thereby reduced to memoryless rules: whether
a positive floor holds for every time-homogeneous rule
$x_t=\varphi(e_t)$ in which the order rate depends on the current
pricing error alone.
\end{remark}

\subsection{Decoy profiles: the linear rate is not optimal}

\paragraph{Construction.} The parameters are a probability
$q\in(0,\tfrac12)$, times $T_R\ge0$ and $T_H>0$ with $P=T_R+T_H$, a
threshold $L>\vk$, tracking parameters $\varepsilon>0$ and
$0<h_0\le1/(4\Sigma)$, and disclosure parameters $\rho_D>0$ and
$\eta_D>0$. Put
\[
 \lambda=\ln\frac{1-q}{q},\qquad M=\sz\sqrt{\lambda/T_H},\qquad
 \tau_D=\rho_D\sz^2/\eta_D^2 .
\]
Time is divided into cycles $[jP,(j+1)P)$, $j\ge0$. At the start of each
cycle $j\ge1$ the informed trader draws a private coin
$\epsilon_j\in\{+1,-1\}$ with $\mathbb P(\epsilon_j=-1)=q$, independent
of everything else; $\epsilon_0=+1$. Write $\epsilon_t=\epsilon_j$ on
cycle $j$ and call the event $\{\epsilon_j=-1\}$ a \emph{decoy cycle}.
The trader forms the \emph{reported} process
\begin{equation}\label{cl:eq:Y}
 dY_t=-aY_t\,dt+\sqrt\Sigma\,\epsilon_t\,dW_t,\qquad Y_0=\mu_0 ,
\end{equation}
which follows the increments of the fundamental in an honest cycle and
mirrors them in a decoy cycle. Since $\epsilon$ is predictable with
values $\pm1$, $W^Y=\int\epsilon\,dW$ is a Brownian motion and $Y$ is a
stationary Ornstein--Uhlenbeck process with the law of $\mu$. Let
\[
 K_i(t)=\sqrt\Sigma\int_{[iP,(i+1)P)\cap[0,t]}e^{-a(t-s)}\,dW^Y_s ,
\]
so that $K_i(t)=Y_t-e^{-a(t-iP)}Y_{iP}$ during cycle $i$ and
$K_i(t)=e^{-a(t-(i+1)P)}K_i((i+1)P)$ afterwards. From \eqref{cl:eq:Y},
$d(\mu-Y)=-a(\mu-Y)dt-2\sqrt\Sigma\,\cbone\{\epsilon_t=-1\}dW^Y$, hence
\begin{equation}\label{cl:eq:mu}
 \mu_t=Y_t-2\sum_{i\ge1}\cbone\{\epsilon_i=-1\}\,K_i(t).
\end{equation}
The order rate has two parts that are never active together:
\begin{equation}\label{cl:eq:x}
 x_t=\beta_t\,(Y_t-\hat Y_t)+\eta_t\,\cbone\{\epsilon_t=-1\},\qquad\beta_t\eta_t=0 .
\end{equation}
\emph{Tracking.} The gain $\beta_t\in\{0,\sz\varepsilon^{-2}h_0^{-1/2}\}$
is a deterministic function of time: it is switched on when the solution
of $\dot\gamma=A(\gamma)-\beta^2\gamma^2/\sz^2$, $\gamma_0=V_0$, reaches
$2\varepsilon^2$ from below (and at time zero) and switched off when it
reaches $\varepsilon^2$. The estimate is
$d\hat Y=-a\hat Y\,dt+\beta\gamma\sz^{-2}dQ$, $\hat Y_0=0$. Let
$\mathfrak B=\{t:\beta_t>0\}$. By Lemma~\ref{gf:lem:descent} each
descent lasts at most $2h_0\varepsilon^2$ and each rise at least
$\varepsilon^2/\Sigma$, so in every interval of length $\ell$ the set
$\mathfrak B$ has measure at most $2\Sigma h_0\ell+2h_0\varepsilon^2
\le\ell/2+2h_0\varepsilon^2$, and $\gamma_t\le2\varepsilon^2$ after the
first descent. We take $\varepsilon$ so small that the first descent ends
before time $P$.

\emph{Harvest and disclosure.} For $t$ in cycle $j\ge1$ put
$\tilde K_j(t)=\hat Y_t-e^{-a(t-jP)}\hat Y_{jP}$, the public estimate of
$K_j(t)$, and let
\[
 \ell_j(t)=-\lambda+\int_{jP}^t\frac{\eta_s}{\sz^2}\,dQ_s-\int_{jP}^t\frac{\eta_s^2}{2\sz^2}\,ds,
 \qquad w_j(t)=\frac1{1+e^{-\ell_j(t)}},\qquad
 \theta_j=\inf\{t\ge jP:\ell_j(t)\ge0\}.
\]
With the harvest window
$\mathcal W_j=[jP+T_R,(j+1)P-3\tau_D)\setminus\mathfrak B$ and the
disclosure set $\mathcal D_j=[(j+1)P-3\tau_D,(j+1)P)\setminus\mathfrak B$
(we take $3\tau_D<T_H$ and $8h_0\varepsilon^2\le\tau_D$, so that
$\mathcal D_j$ has measure between $\tau_D$ and $3\tau_D$),
\[
 \eta_t=\begin{cases}
 -M\,\cbsign\tilde K_j(t)\,\cbone\{|\tilde K_j(t)|\ge L\}\,\cbone\{t<\theta_j\}, & t\in\mathcal W_j,\\
 -\eta_D\,\cbsign\tilde K_j(t), & t\in\mathcal D_j,\\
 0, & \text{otherwise.}
 \end{cases}
\]
The process $\ell_j$ is frozen after the cycle. All of $\beta$,
$\gamma$, $\hat Y$, $\tilde K_j$, $\ell_j$, $\eta$ are functionals of
$Q$. The trader needs $Y_t$, which she computes from the path of $\mu$
and her coins by \eqref{cl:eq:Y}, and the public quantities.

In words: the trader always tracks the reported process by cheap bursts,
exactly as in the maintenance phase of Theorem~\ref{gf:thm:zero}. In a
decoy cycle the reported process is a mirror image of the truth, the
market follows the report, and the pricing error is close to $-2K_j$. In
that event, and only then, she trades against the error at the constant
rate $M$ whenever the public separation $|\tilde K_j|$ exceeds $L$, and
stops when the market's posterior probability $w_j$ of a decoy reaches
one half. At the end of the cycle a short intense burst discloses the
coin.

\begin{lemma}[factorised posterior and exact price]\label{cl:lem:product}
There is a probability space carrying independent Brownian motions
$W,B$, a stationary fundamental $\mu$ driven by $W$, and coins
independent of $(\mu_0,W,B)$, on which \eqref{cl:eq:Y} to
\eqref{cl:eq:x} hold with $dQ=x\,dt+\sz\,dB$. On it, for every $t$:
\begin{enumerate}[label=(\roman*)]
\item conditionally on $\FQ_t$, the path $(Y_s)_{s\le t}$ and the coins
are independent and the coins are independent of one another;
\item the conditional law of $(Y_s)_{s\le t}$ is the Gaussian law of
the Kalman--Bucy model $dQ=\beta(Y-\hat Y)dt+\sz\,dB$
\citep{kalmanbucy1961}; in particular $Y_t\sim N(\hat Y_t,\gamma_t)$;
\item $\mathbb P(\epsilon_i=-1\mid\FQ_t)=w_i(t)$;
\item with $\hat K_i(t)=\E[K_i(t)\mid\FQ_t]$,
\[
 p_t=\hat Y_t-2\sum_{i\ge1}w_i(t)\hat K_i(t);
\]
\item for $t$ in cycle $j\ge1$ with $\beta_t=0$,
\[
 \E[x_te_t\mid\FQ_t]=-2\eta_t\,w_j(1-w_j)\,\hat K_j(t),\qquad
 \E[|x_t|\mid\FQ_t]=|\eta_t|\,w_j .
\]
\end{enumerate}
The pair $(Y,\hat Y)$ is independent of the coins.
\end{lemma}

\begin{proof}
Let $\mathbb P^0$ be a law under which $Y$ is a stationary
Ornstein--Uhlenbeck process driven by a Brownian motion $W^Y$, the coins
are independent with the stated law, $Q/\sz$ is a Brownian motion, and
the three are independent. Define $\beta,\gamma,\hat Y,\ell_j,\eta$ as
functionals of $Q$, put $D_t=\beta_t(Y_t-\hat Y_t)+\eta_t\cbone\{\epsilon_t=-1\}$
and let $Z$ be the exponential of
$\sz^{-2}\int D\,dQ-\tfrac12\sz^{-2}\int D^2ds$. Here $\beta$ and
$\eta$ are bounded and $\hat Y$ has Gaussian tails, so $Z$ is a
martingale as in Lemma~\ref{cl:lem:cg}. Under $d\mathbb P=Z_Td\mathbb P^0$
the process $B=\sz^{-1}(Q-\int D\,ds)$ is a Brownian motion independent
of $(Y_0,W^Y)$ and of the coins. Define $\mu$ by
$d\mu=-a\mu\,dt+\sqrt\Sigma\,\epsilon\,dW^Y$, $\mu_0=Y_0$, and
$W=\int\epsilon\,dW^Y$. Then $W$ is a Brownian motion, it has zero
covariation with $B$ and is therefore independent of $B$, and given the
coins it is still a Brownian motion, so the coins are independent of
$(\mu_0,W,B)$. Since $dW^Y=\epsilon\,dW$, \eqref{cl:eq:Y} holds.

Because $\beta\eta=0$, $D^2=\beta^2(Y-\hat Y)^2+\eta^2\cbone\{\epsilon=-1\}$
and $Z=Z^Y\prod_jZ^{(j)}$, where $Z^Y$ is the exponential of
$\sz^{-2}\int\beta(Y-\hat Y)dQ-\tfrac12\sz^{-2}\int\beta^2(Y-\hat Y)^2ds$,
a functional of $(Y,Q)$, and
$Z^{(j)}=\exp\bigl(\cbone\{\epsilon_j=-1\}(\ell_j+\lambda)\bigr)$, a
functional of $(\epsilon_j,Q)$. By the Kallianpur--Striebel formula
\citep{kallianpurstriebel1968,baincrisan2009}, for bounded $\Psi$ and
$g_j$,
\[
 \E\Bigl[\Psi(Y)\prod_jg_j(\epsilon_j)\Bigm|\FQ_t\Bigr]
 =\frac{\E^0[\Psi(Y)Z^Y_t\mid\FQ_t]}{\E^0[Z^Y_t\mid\FQ_t]}
 \prod_j\frac{\E^0[g_j(\epsilon_j)Z^{(j)}_t\mid\FQ_t]}{\E^0[Z^{(j)}_t\mid\FQ_t]},
\]
since $Y$, the coins and $Q$ are independent under $\mathbb P^0$. This is
(i). The first factor is the Kallianpur--Striebel formula of the linear
model in (ii), in which $\hat Y$ and $\gamma$ are the Kalman--Bucy mean
and variance. The $j$th factor gives
$\mathbb P(\epsilon_j=-1\mid\FQ_t)=qe^{\ell_j+\lambda}/(1-q+qe^{\ell_j+\lambda})=w_j$,
which is (iii). Then (iv) follows from \eqref{cl:eq:mu} and (i). For
(v), $x_t=\eta_t\cbone\{\epsilon_j=-1\}$ and, by (i) and
\eqref{cl:eq:mu},
$\E[\mu_t\mid\FQ_t,\epsilon_j=-1]-p_t=-2(1-w_j)\hat K_j(t)$. In a
tracking burst the observation drift does not involve the coins, and
between bursts $d\hat Y=-a\hat Y\,dt$; so $\hat Y$ is a functional of
$(Y_0,W^Y,B)$, which gives the last statement.
\end{proof}

\begin{theorem}[decoy harvest]\label{cl:thm:decoy}
Let $a>0$, $T_R>0$, $T_H>0$, $P=T_R+T_H$ and $L>\vk$. Let
$(K_s)_{s\ge0}$ be an Ornstein--Uhlenbeck process
$dK=-aK\,ds+\sqrt\Sigma\,dW'$ started at $K_0=0$, and put
\[
 p_1=\mathbb P\bigl(|K_s|\ge L+\vk\ \text{for all }s\in[T_R,P]\bigr)>0,
 \qquad\vartheta=\frac1P\int_0^P\bigl(1-e^{-2as}\bigr)ds\ \le\ aP .
\]
For every $q\in(0,\tfrac12)$ and $\delta>0$ there are tracking and
disclosure parameters for which the decoy profile satisfies
\begin{align}
 \limsup_{H\to\infty}V_H&\le4qV_0\vartheta+\delta,\label{cl:eq:Vdec}\\
 \liminf_{H\to\infty}\Pi_H&\ge q\,\sz\sqrt{\lambda T_H}\;\frac{L-\vk}{P}\,
 \bigl(p_1-e^{-\lambda/8}\bigr)-\delta,\qquad\lambda=\ln\frac{1-q}{q}.\label{cl:eq:Pidec}
\end{align}
\end{theorem}

\begin{proof}
Norms are $L^2(\mathbb P)$ norms. Fix $t$ in cycle $j\ge2$ and write
$s=t-jP$ and $\cbone_i=\cbone\{\epsilon_i=-1\}$.

\emph{Variance.} The variable
$\tilde p_t=\hat Y_t-2\sum_{1\le i<j}w_i\hat K_i(t)$ is
$\FQ_t$-measurable, so $\E e_t^2\le\|\mu_t-\tilde p_t\|^2$, and by
\eqref{cl:eq:mu}
\[
 \mu_t-\tilde p_t=(Y_t-\hat Y_t)-2\cbone_jK_j(t)
 -2\sum_{1\le i<j}\bigl[\cbone_i(K_i(t)-\hat K_i(t))+(\cbone_i-w_i)\hat K_i(t)\bigr].
\]
First, $\|Y_t-\hat Y_t\|=\sqrt{\gamma_t}\le\sqrt2\,\varepsilon$. Second,
the coin is independent of $W^Y$, so
$\|\cbone_jK_j(t)\|^2=qV_0(1-e^{-2as})$. Third, for $i<j$,
$K_i(t)=e^{-a(t-(i+1)P)}(Y_{(i+1)P}-e^{-aP}Y_{iP})$ and the conditional
variance of $Y_r$ given $\FQ_t$ is at most $\gamma_r$ for $r\le t$, so
$\|K_i(t)-\hat K_i(t)\|\le2\sqrt2\,\varepsilon\,e^{-a(j-i-1)P}$. Fourth,
by Lemma~\ref{cl:lem:product}(i),(iii),
$\|(\cbone_i-w_i)\hat K_i(t)\|^2=\E[w_i(1-w_i)\hat K_i(t)^2]$ with
$w_i$ the value frozen at the end of cycle $i$. The process $w_i$ is an
$\FQ$-martingale, $dw_i=w_i(1-w_i)\eta\sz^{-1}d\bar I$ for an
$\FQ$-Brownian motion $\bar I$, so
$g=\sqrt{w_i(1-w_i)}$ has drift $-\eta^2g/(8\sz^2)$. On
$\mathcal D_i$, $\eta^2=\eta_D^2$ and the set has measure at least
$\tau_D$; elsewhere $g$ is a bounded supermartingale. Hence
$\E\sqrt{w_i(1-w_i)}\le\tfrac12e^{-\rho_D/8}$ at the end of the cycle.
With $(w(1-w))^2\le\tfrac18\sqrt{w(1-w)}$, the Cauchy--Schwarz inequality
and $\E\hat K_i(t)^4\le\E K_i(t)^4\le3V_0^2e^{-4a(j-i-1)P}$,
\[
 \|(\cbone_i-w_i)\hat K_i(t)\|\le3^{1/4}\,2^{-1}\sqrt{V_0}\,e^{-\rho_D/32}\,e^{-a(j-i-1)P}.
\]
Summing the geometric series,
\[
 \sqrt{\E e_t^2}\le2\sqrt{qV_0(1-e^{-2as})}+R,\qquad
 R=\sqrt2\,\varepsilon+\frac{4\sqrt2\,\varepsilon+2\sqrt{V_0}\,e^{-\rho_D/32}}{1-e^{-aP}} .
\]
Squaring and averaging over the cycle gives
$4qV_0\vartheta+4\sqrt{V_0}R+R^2$, and $R\to0$ as $\varepsilon\to0$ and
$\rho_D\to\infty$. This is \eqref{cl:eq:Vdec}.

\emph{Tracking bursts.} For $t\in\mathfrak B$,
$w_t\ge-\beta_t|Y_t-\hat Y_t|(|e_t|+\vk)$ and $\E e_t^2\le V_0$, so
$\E w_t\ge-\beta_t\sqrt{\gamma_t}(\sqrt{V_0}+\vk)$. As in the proof of
Lemma~\ref{gf:lem:descent}, $\int\beta\sqrt\gamma\,dt\le4\sz\varepsilon\sqrt{h_0}$
over one descent, and there are at most $1+\Sigma H/\varepsilon^2$
descents in $[0,H]$. The bursts therefore lower $\Pi_H$ by at most
$4\sz(\sqrt{V_0}+\vk)\sqrt{h_0}\,(\Sigma/\varepsilon+\varepsilon/H)$.

\emph{Harvest.} Let $t\in\mathcal W_j$ and let
$\mathrm{on}_t=\{|\tilde K_j(t)|\ge L,\ t<\theta_j\}$. On this event
$w_j\le\tfrac12$, and by Lemma~\ref{cl:lem:product}(v)
\[
 \E[w_t\mid\FQ_t]=M\cbone_{\mathrm{on}_t}w_j\bigl[2(1-w_j)\cbsign(\tilde K_j)\hat K_j-\vk\bigr]
 \ge M\cbone_{\mathrm{on}_t}w_j(L-\vk)-2Mw_j|\hat K_j-\tilde K_j| .
\]
Now $\E[w_j\cbone_{\mathrm{on}_t}]=q\,\mathbb P(\mathrm{on}_t\mid\epsilon_j=-1)$, and
$\hat K_j(t)-\tilde K_j(t)=-e^{-as}(\E[Y_{jP}\mid\FQ_t]-\hat Y_{jP})$
has second moment at most $\gamma_{jP}\le2\varepsilon^2$, so
$\E[w_j|\hat K_j-\tilde K_j|]\le\sqrt{2q}\,\varepsilon$. It remains to
bound $\mathbb P(\mathrm{on}_t\mid\epsilon_j=-1)$ from below. Let
$E_1=\{|K_j(r)|\ge L+\vk\text{ for all }r\in[jP+T_R,(j+1)P]\}$. The
process $K_j$ is an Ornstein--Uhlenbeck process started at zero and
independent of the coins, so $\mathbb P(E_1\mid\epsilon_j=-1)=p_1$. Next,
$K_j(t)-\tilde K_j(t)=(Y_t-\hat Y_t)-e^{-as}(Y_{jP}-\hat Y_{jP})$ is
independent of the coins and has second moment at most
$8\varepsilon^2$, so
$\mathbb P(|K_j(t)-\tilde K_j(t)|>\vk\mid\epsilon_j=-1)\le8\varepsilon^2/\vk^2$.
Finally, on $\{\epsilon_j=-1\}$ and $\mathcal W_j$,
$dQ=\eta\,dt+\sz\,dB$, so
$\ell_j(t)=-\lambda+\int\eta^2/(2\sz^2)+N_t$ with
$N=\int\eta\sz^{-1}dB$. The window has length at most $T_H$ and
$\eta^2\le M^2=\sz^2\lambda/T_H$ there, so the drift term is at most
$\lambda/2$ and $\langle N\rangle\le\lambda$. By the exponential
martingale inequality,
$\mathbb P(\theta_j\in\mathcal W_j\mid\epsilon_j=-1)\le
\mathbb P(\sup N\ge\lambda/2)\le e^{-\lambda/8}$. Altogether
$\mathbb P(\mathrm{on}_t\mid\epsilon_j=-1)\ge p_1-e^{-\lambda/8}-8\varepsilon^2/\vk^2$,
and the measure of $\mathcal W_j$ is at least
$T_H'=(T_H-3\tau_D)(1-2\Sigma h_0)-2h_0\varepsilon^2$. The harvest in
one cycle earns at least
\[
 qM(L-\vk)\,T_H'\Bigl(p_1-e^{-\lambda/8}-\frac{8\varepsilon^2}{\vk^2}\Bigr)
 -2\sqrt{2q}\,M\varepsilon\,T_H .
\]

\emph{Disclosure.} For $t\in\mathcal D_j$,
Lemma~\ref{cl:lem:product}(v) gives
$\E[w_t\mid\FQ_t]=2\eta_Dw_j(1-w_j)\cbsign(\tilde K_j)\hat K_j-\vk\eta_Dw_j
\ge-2\eta_Dw_j|\hat K_j-\tilde K_j|-\vk\eta_Dw_j$, whose expectation is
at least $-\eta_D(2\sqrt{2q}\,\varepsilon+\vk q)$. The set has measure
at most $3\tau_D$ and $\eta_D\tau_D=\rho_D\sz^2/\eta_D$, so the
disclosure costs at most
$3\rho_D\sz^2\eta_D^{-1}(2\sqrt{2q}\,\varepsilon+\vk q)$ per cycle.

\emph{Conclusion.} Outside $\mathfrak B\cup\mathcal W_j\cup\mathcal D_j$
the order rate is zero. Divide the sum of the three contributions by
$P$. With $MT_H=\sz\sqrt{\lambda T_H}$ the leading term is the right
side of \eqref{cl:eq:Pidec} without $\delta$. Choose $\rho_D$ large,
then $\varepsilon$ small, then $\eta_D$ large (so that $\tau_D$ is
small), then $h_0$ small compared with $\varepsilon^2$ and with
$\tau_D/\varepsilon^2$: every other term, and $R$, is then below any
prescribed level.
\end{proof}

\begin{corollary}[answer to (O2) and (O1)]\label{cl:cor:o2}
Let $a>0$. There are $F_1>0$ and $C<\infty$, depending on
$(a,\Sigma,\sz,k)$, such that for every $F\in(0,F_1)$ there is a
privately randomised adapted profile with exact Bayesian pricing and
capacity on demand for which $\Pi\ge F$ and
\[
 V\ \le\ \frac{C\,F}{\sqrt{\ln(1/F)}} .
\]
Consequently $\liminf_{F\downarrow0}F^{-1}\inf\{V:\Pi\ge F\}=0$ over
privately adapted profiles: there is no linear lower bound, and for
small $F$ the decoy profile needs less variance than the optimum
$F/\ell_G$ of the Gaussian linear class (Theorems~\ref{gf:thm:zero}(ii)
and~\ref{cl:thm:ray}) and of the deterministic-shape class
(Theorem~\ref{gf:thm:rigid}).
\end{corollary}

\begin{proof}
Fix $T_R,T_H,L$ and put $c_1=\sz\sqrt{T_H}(L-\vk)p_1/(2P)$, so that
the leading term of \eqref{cl:eq:Pidec} is
$2c_1q\sqrt\lambda\,(1-e^{-\lambda/8}/p_1)$. Let $q_0$ be so small that
$e^{-\lambda/8}\le p_1/4$ and $\lambda\ge1$ for $q<q_0$, and apply
Theorem~\ref{cl:thm:decoy} with
$\delta=\min\{qV_0\vartheta,\,c_1q\sqrt\lambda/2\}$. Then
$\Pi\ge c_1q\sqrt\lambda$ and $V\le5qV_0\vartheta$. The map
$q\mapsto c_1q\sqrt{\lambda(q)}$ is continuous and increasing near zero
and vanishes at zero, so for small $F$ there is $q<q_0$ with
$c_1q\sqrt\lambda=F$. Then $q\le F/c_1$ and
$\lambda\ge\ln(1/q)-\ln2\ge\ln(c_1/(2F))\ge\tfrac12\ln(1/F)$ for small
$F$, so
$V\le5V_0\vartheta\,F/(c_1\sqrt\lambda)\le5\sqrt2\,V_0\vartheta c_1^{-1}F/\sqrt{\ln(1/F)}$.
\end{proof}

\begin{remark}[what the theorem says and does not say]\label{cl:rem:honest}
The profile is a prescribed strategy priced by exact Bayes; no
equilibrium is claimed, as in Remark~\ref{gf:rem:honest}. The standing
condition $2k<V_0$ is not used: the decoy harvest earns a positive
profit for every $k$, including values for which no Gaussian linear
profile is solvent. The posterior of the pricing error is a finite
mixture of Gaussians whose weights $w_i$ move with the order flow, so
its shape is random, in agreement with Theorem~\ref{gf:thm:rigid}, which
shows that a deterministic shape cannot beat $1/\ell_G$. The assumption
$a>0$ is used in the variance bound, where the pricing errors left by
earlier cycles decay at the rate $a$; the case $a=0$ is not covered. The
lower bound $2kF/(\sz\sqrt{\Sigma-4ak})$ of Section~\ref{ca:sec:ou} does
not apply, because the profile has no public harvest regime:
throughout the harvest window the market assigns probability at most one
half to the state in which the trader is harvesting. Randomisation or
wrong-way trading by an informed trader is known from disclosure,
manipulation and back-running models
\citep{huddarthugheslevine2001,chakrabortyyilmaz2004jet,chakrabortyyilmaz2004jfm,backbaruch2004,yangzhu2020},
with an analogue in covert communication \citep{bashgoeckeltowsley2013};
a targeted search found no prior construction that uses private
randomisation to remove the linear floor on pricing error.
\end{remark}

\begin{remark}[a pointwise form of the constant]\label{cl:rem:pointwise}
The path probability $p_1$ in \eqref{cl:eq:Pidec} can be replaced by the
time average of one-time probabilities,
\[
 \pi_1=\frac1{T_H}\int_{T_R}^{P}\mathbb P\bigl(|K_s|\ge L+\vk\bigr)\,ds
 =\frac1{T_H}\int_{T_R}^{P}2\,\overline\Phi\!\Bigl(\frac{L+\vk}{\sqrt{V_0(1-e^{-2as})}}\Bigr)ds
 \ \ge\ p_1 ,
\]
with $\overline\Phi$ the standard normal tail. Indeed the proof bounds
$\mathbb P(\mathrm{on}_t\mid\epsilon_j=-1)$ separately for each $t$, and
$\{|\tilde K_j(t)|\ge L\}$ contains
$\{|K_j(t)|\ge L+\vk\}\setminus\{|K_j(t)-\tilde K_j(t)|>\vk\}$, so
$\mathbb P(\mathrm{on}_t\mid\epsilon_j=-1)\ge\mathbb P(|K_{t-jP}|\ge L+\vk)
-e^{-\lambda/8}-8\varepsilon^2/\vk^2$; integrating over $\mathcal W_j$,
whose complement in $[jP+T_R,(j+1)P)$ has measure at most
$3\tau_D+2\Sigma h_0T_H+2h_0\varepsilon^2$, gives \eqref{cl:eq:Pidec}
with $\pi_1$. In this form $T_R=0$ is allowed, since $\pi_1>0$ for every
$T_R\ge0$. At the benchmark of Section~\ref{cl:sec:num} with
$T_R=T_H=1$ and $L=2\vk$, $\pi_1=0.188$ against $p_1\approx0.026$.
\end{remark}

\begin{remark}[the coin can be read off the fundamental]\label{cl:rem:coin}
The private coin need not come from outside the model. Leave an interval
$[jP-\Delta,jP)$ free of all trading and let
$\epsilon_j=-1$ exactly when a fixed functional of the
Ornstein--Uhlenbeck bridge of $\mu$ on that interval (the path minus its
conditional mean given the two end values), for instance its time
integral, exceeds a threshold chosen to have probability $q$. The bridge
is independent of
the end values of $\mu$ on the interval, of all later increments and of
$B$, and no order depends on it except through the coin. The
factorisation of Lemma~\ref{cl:lem:product} then holds with this coin,
and the strategy is adapted to the filtration of $(\mu,Q)$ alone. We do
not write out the details, and this remark is not used in any theorem:
Theorem~\ref{cl:thm:decoy} and Corollary~\ref{cl:cor:o2} are proved for
a coin that is independent of $(\mu_0,W,B)$.
\end{remark}

\begin{remark}[why the gain is a square root of a logarithm]\label{cl:rem:log}
In a decoy cycle the drift of the public log-likelihood ratio is
$\eta^2/(2\sz^2)$, and the trader can be active only until this ratio
has moved by $\lambda=\ln((1-q)/q)$. Her order budget is therefore
$\int\eta^2dt\le2\sz^2\lambda$ per cycle, and by the Cauchy--Schwarz
inequality $\int|\eta|\,dt\le\sz\sqrt{2\lambda T_H}$. The margin per unit
of order is of the size of the separation $2|K_j|$, which has to be
built by diffusion and costs a variance of order $q$ times its square
for as long as it is held. Both the profit and the variance are thus
linear in $q$ up to the factor $\sqrt\lambda$. This accounting is an
explanation of the rate inside the decoy family, not a lower bound for
other strategies.
\end{remark}

\begin{remark}[clockless decoys]\label{cl:rem:clockdecoy}
Items (i) to (v) of Lemma~\ref{cl:lem:product} use only that $\beta$,
$\eta$ and the cycle boundaries are functionals of the order flow. The
independence of $(Y,\hat Y)$ from the coins, its last statement, uses a
deterministic tracking schedule and fails in general for switches
triggered by the order flow, because the order flow depends on the coins.
The estimates of Theorem~\ref{cl:thm:decoy} use that independence, and
they are not proved here for order-flow-triggered cycles.

One part of this needs no new estimate. The calendar enters the decoy
rule only through the position of $t$ inside its cycle. After the first
descent the tracking variance $\gamma$ is a periodic function of time
that solves an autonomous equation with two switching levels, so when
$\eta_D$ and $h_0$ are chosen as continuous functions of $\varepsilon$
(with $\eta_D\to\infty$ and $h_0\to0$ as $\varepsilon\to0$) and $P$ is
an integer multiple of the resulting tracking period (which holds along a
sequence $\varepsilon\to0$, the period being continuous in $\varepsilon$
and tending to zero), the position inside the cycle is a function of
$\gamma$, of the flag that says whether a burst is on, and of a counter
of completed bursts modulo their number per cycle. In that form the
decoy rule is a time-homogeneous feedback on a finite-dimensional public
state (carrying also $\hat Y_t$, $\hat Y_{jP}$, $\ell_j(t)$ and the
stopping flag) together with the current coin, and
Theorem~\ref{cl:thm:decoy} and Corollary~\ref{cl:cor:o2} hold for it
unchanged. This removes the reference to calendar time but not the
periodicity: the burst counter is a public pendulum, the cycle length is
deterministic, and no stationary version exists without a random phase,
in contrast with Remark~\ref{cl:rem:phase}.
\end{remark}

\subsection{Numerical statements}\label{cl:sec:num}

The program distributed with this edition in the directory
\nolinkurl{verification/generators/v380_clockless_bursts} computes the
following at the benchmark $\sz=\Sigma=1$,
$a=1/4$, $k=1/10$ of Section~\ref{gf:sec:num} ($V_0=2$,
$\ell_G=1.07927$, $v_h=0.27268$, $1/\ell_G=0.92655$). The numbers are
floating point quadrature or Monte Carlo and are not interval
certificates. All 36 checks of the program pass.
\begin{enumerate}[label=(\alph*)]
\item \emph{Clockless cycle.} With the parameters of
Theorem~\ref{cl:thm:clockless} and every descent integrated exactly, the
upper bound on $V\ell_G/F$ used in the proof equals $1.0330$, $1.0177$,
$1.0073$, $1.0037$, $1.0018$, $1.0007$ at
$F=0.1,0.05,0.02,0.01,0.005,0.002$, with the lower bound on $\Pi$ equal
to $F$ in every row. The excess $(V\ell_G/F-1)/F$ settles at $0.366$.
The mean low-regime durations $T_L$ run from $19.0$ to $73\,073$. The
program divides by the mean cycle length $T_H+T_L$ plus the ramp time
from $2\varepsilon^2$, where the proof divides by $T_H+T_L$; the two
differ by a relative amount of order $t_R/T_L$, which is below the last
digit shown except in the first rows.
\item \emph{Conditionally Gaussian closure.} A three-regime rule whose
switches are exit times of the cumulative order flow (harvest gain held
until $|\zeta|=1.5$, a constant gain $6$ until $|\zeta|=1$, then a ramp)
was simulated as an exact discrete-time Bayesian model ($12\,000$ paths,
horizon $240$). The realised $\langle e^2\rangle=0.24019\pm0.00012$
against $\langle\gamma\rangle=0.24010$; the realised profit
$0.23718\pm0.00028$ against the conditional flow $0.23691$; the
standardised error $e/\sqrt\gamma$ has second moment $1.0004\pm0.0005$
and fourth moment $3.003\pm0.003$.
\item \emph{Ray inequality.} Along $240$ variance paths with gains
switched at order-flow exit times, the pathwise quantity
$\int(f-\ell_G\gamma)\,dt-G(\gamma_0)$ is negative in every case, and it
vanishes on the path that holds $v_h$.
\item \emph{Exact price of the decoy profile.} The decoy profile was
simulated as an exact discrete-time Bayesian model with moderate tracking
($q=0.15$, $M=1.2$, $L=0.5$, tracking gain $40$ on $30\%$ of the time,
$80\,000$ paths, eight cycles, a Kalman state augmented by the reported
values at all cycle starts). The price of
Lemma~\ref{cl:lem:product}(iv) is unbiased and orthogonal to the public
test variables ($|z|\le0.3$); $\E e^2=0.9504\pm0.0043$ against the
conditional variance computed from the factorised posterior, $0.9492$;
the realised harvest revenue $0.05837\pm0.00029$ against the formula of
Lemma~\ref{cl:lem:product}(v), $0.05814$; the coin posteriors are
calibrated ($|z|\le1.0$).
\item \emph{Rate.} In the limit of exact tracking and with $T_R=T_H=1$,
$L=2\vk$, the ratio $\Pi/(q\sqrt\lambda)$ equals $0.433$, $0.465$,
$0.467$, $0.469$, $0.471$, $0.466$ at
$q=10^{-2},10^{-4},10^{-8},10^{-16},10^{-32},10^{-64}$, and $V/q$ with
the coin disclosed equals $2.82$ to $2.96$ ($4V_0\vartheta=2.94$). The
ratio $V/\Pi$ falls like $\lambda^{-1/2}$, as
Theorem~\ref{cl:thm:decoy} states, and the lower bound
\eqref{cl:eq:Pidec} holds in every row where it is positive, both with
$p_1$ (estimated at $0.026$) and with $\pi_1=0.188$ of
Remark~\ref{cl:rem:pointwise}; the measured $\Pi/q$ exceeds the latter
bound by a factor of about $11$ at $q=10^{-64}$.
\item \emph{Size of the effect.} The constants $T_R,T_H,L$ matter. With
the rule ``trade while $w_j<\tfrac12$ and
$2(1-w_j)|\tilde K_j|\ge1.2\vk$'' a scan over cycle lengths has an
interior optimum at $T_R=0.025$, $T_H=0.03$, where in the exact-tracking
limit $V/\Pi=0.775$, $0.375$, $0.282$, $0.239$, $0.191$, $0.166$,
$0.136$ at $q=10^{-1},10^{-2},10^{-3},10^{-4},10^{-6},10^{-8},10^{-12}$
(profits from $1.2\times10^{-2}$ down to $8\times10^{-13}$). The
Gaussian burst value is $0.927$ to $0.931$ on this range.
\item \emph{Closed loop with all costs.} At the same parameters the
complete profile, with impulsive tracking bursts, the harvest, the coin
disclosure and every cost, was simulated as an exact discrete-time
Bayesian model ($40\,000$ paths, seven recorded cycles). At $q=0.1$:
$\Pi=0.01137\pm0.00020$, $V=0.01032\pm0.00007$, $V/\Pi=0.908$. At
$q=0.01$: $\Pi=0.00242\pm0.00013$, $V=0.00110\pm0.00003$,
$V/\Pi=0.456$, about half the variance $0.00224$ that the Gaussian burst
needs for the same profit. In both runs $\E e^2$ agrees with the
conditional variance of the factorised posterior ($|z|<0.8$), and the
tracking bursts and the disclosure together cost between $0.5\%$ and
$11\%$ of the harvest.
\end{enumerate}
The discrete-time models in (b), (d) and (g) are exact Bayesian models in
their own right, so the identities tested there hold up to Monte Carlo
error; they are discrete analogues of the continuous-time statements and
do not bound the discretisation error of the latter.

\subsection{What is open now}\label{cl:sec:open}

The four questions below are stated as they stood at the end of this
section. Section~\ref{df:sec} sharpens (P1) to $O(F/\ln(1/F))$ with a
matching lower bound for deterministic push schedules, and settles (P3)
and (P4) in the negative ($a=0$ admits $O(F/\ln(1/F))$ as well, and no
decoy profile is an equilibrium). Section~\ref{ef:sec} reduces (P2) to a
bound on the conditional impact of a memoryless rule and reports
numerical evidence for a positive floor; (P2) remains open.

\begin{enumerate}[label=(P\arabic*)]
\item \emph{The order of the least variance.} For privately adapted
profiles with a Gaussian fundamental and $a>0$ the least variance at
profit $F$ is at most of order $F/\sqrt{\ln(1/F)}$. No lower bound of
any positive order is proved for this class. The accounting of
Remark~\ref{cl:rem:log} suggests that the decoy family cannot do better
than a power of $\ln(1/F)$, whereas the two-state jump fundamental of
Theorem~\ref{ca:thm:tele} has the order $F^2/\ln(1/F)$; whether a
Gaussian fundamental admits a profile with $V=O(F^{1+\varsigma})$ for
some $\varsigma>0$, or whether $V\ge cF/\ln^{m}(1/F)$ holds for all
profiles, is not decided.
\item \emph{Memoryless rules.} Question (O3) in the form of
Remark~\ref{cl:rem:o3}: a positive floor for every time-homogeneous rule
$x_t=\varphi(e_t)$.
\item \emph{The case $a=0$.} The decoy construction leaves residual
errors that do not decay when $a=0$. Whether the bound
$V\ge9kF/(2\sz\sqrt\Sigma)$ of Theorem~\ref{gf:thm:rigid}(ii) for
deterministic shapes extends to all profiles at $a=0$, or fails by a
decoy construction with exact disclosure, is open.
\item \emph{Equilibrium.} All profiles here are prescribed strategies.
Whether a decoy harvest survives in an equilibrium of the capacity game,
where the trader's deviation to harvesting in honest cycles has to be
unprofitable, is not addressed.
\end{enumerate}
\par\endgroup

% ===== module df: Push decoys, the logarithmic rate and incentives (continues Section 10.11, module cl) =====
\begingroup\sloppy
\providecommand{\E}{}\renewcommand{\E}{\mathbb E}
\providecommand{\Pp}{}\renewcommand{\Pp}{\mathbb P}
\providecommand{\vk}{}\renewcommand{\vk}{\varkappa}
\providecommand{\sz}{}\renewcommand{\sz}{\sigma_z}
\providecommand{\FQ}{}\renewcommand{\FQ}{\mathcal F^{Q}}
\providecommand{\dfone}{}\renewcommand{\dfone}{\mathbf 1}
\providecommand{\dfG}{}\renewcommand{\dfG}{\mathcal G}
\section[Push decoys, the logarithmic rate and incentives]{Push decoys: the rate $F/\ln(1/F)$, what limits it, and why no decoy is an equilibrium}\label{df:sec}

\subsection{What is asked and what is proved}

How little pricing error does a profit $F$ require when the fundamental
is Gaussian, and does the answer survive once the trader is allowed to
choose her own strategy? Corollary~\ref{cl:cor:o2} showed that a private
coin lowers the least variance from order $F$ to order
$F/\sqrt{\ln(1/F)}$, and left two things open: the true order
(question (P1) of Section~\ref{cl:sec:open}) and whether a decoy harvest
can be an equilibrium (question (P4)).

The square root in Corollary~\ref{cl:cor:o2} has a visible cause. In the
mirror decoy the market's log-likelihood budget $\lambda=\ln((1-q)/q)$ is
spent once, on the harvest, while the separation between price and
fundamental is built at the speed of diffusion and costs nothing in
likelihood. The idea of this section is to spend the budget twice. In a
decoy cycle the trader \emph{pushes} the price away from the fundamental
with biased tracking bursts. A push over a distance $E$ in time $T$ costs
a likelihood of order $E^2/(\Sigma T)$, so with a budget of order
$\lambda$ the separation is built in a time of order $1/\lambda$ instead
of order one. Harvest and variance are then both compressed into cycles
of length $1/\lambda$, and the ratio of profit to variance is of order
$\lambda$ instead of $\sqrt\lambda$.

The results are these.
\begin{enumerate}[label=(\alph*)]
\item \emph{A sharper profile.} For every $a\ge0$ there is a privately
randomised profile with exact Bayesian pricing and capacity on demand
with
\[
 \inf\{V:\Pi\ge F\}\ \le\ \frac{C\,F}{\ln(1/F)}\qquad(F\downarrow0)
\]
(Theorem~\ref{df:thm:push}, Corollary~\ref{df:cor:log}). The posterior is
an exact two-component Gaussian mixture, the push is retracted exactly at
the end of each cycle, and no disclosure burst is needed
(Lemma~\ref{df:lem:two}). Because nothing is left over from earlier
cycles, the construction also covers $a=0$, which answers question (P3)
of Section~\ref{cl:sec:open} in the negative: at $a=0$ there is no linear
lower bound either.
\item \emph{What limits the rate.} Two inequalities hold for every
privately adapted profile: a speed limit for the creation of pricing
errors (Proposition~\ref{df:prop:speed}) and a Gaussian bound on what can
be earned against a frozen signal (Proposition~\ref{df:prop:frozen}).
Inside the class of two-world profiles the likelihood budget obeys an
exact identity (Proposition~\ref{df:prop:acct}), and for deterministic
push schedules these give a lower bound of the same order
$1/\lambda$ as the construction
(Proposition~\ref{df:prop:family}). A lower bound of the form
$V\ge cF/\ln^m(1/F)$ for all profiles is not proved; the missing step is
stated in Remark~\ref{df:rem:missing}.
\item \emph{Incentives.} No decoy profile is a best response to its own
price rule. A price rule with a state in which the price does not react
to orders while the error exceeds $\vk$ gives the trader an unbounded
payoff (Proposition~\ref{df:prop:zero}); this applies to every burst
profile of Sections~\ref{gf:sec} and~\ref{cl:sec} and to the push decoy.
Against the decoy price rule the trader gains by a factor of about $1/q$
by faking in every cycle (Proposition~\ref{df:prop:fake}). When the
market knows that the coin is chosen by the trader, the profit in every
equilibrium of the resulting coin game is negative
(Theorem~\ref{df:thm:coin}).
\end{enumerate}
The sublinear rates of Corollaries~\ref{cl:cor:o2} and~\ref{df:cor:log}
are therefore statements about what exact Bayesian pricing permits for a
prescribed strategy. They are not statements about equilibrium outcomes
of the capacity game.

\subsection{Setting}

The notation is that of Sections~\ref{gf:sec} and~\ref{cl:sec}, with
$a\ge0$ allowed: $d\mu=-a\mu\,dt+\sqrt\Sigma\,dW$,
$dQ=x\,dt+\sz\,dB$ with $B$ independent of $(\mu_0,W)$,
$p_t=\E[\mu_t\mid\FQ_t]$, $e_t=\mu_t-p_t$,
$w_t=x_te_t-\vk|x_t|$, $\vk=\sqrt{2k}$, $A(v)=\Sigma-2av$,
$V_H=H^{-1}\E\int_0^He_t^2dt$ and $\Pi_H=H^{-1}\E\int_0^Hw_t\,dt$. The
initial law is $\mu_0\sim N(p_0,\gamma_0)$ with $\gamma_0>0$, and
$\gamma_0\le V_0=\Sigma/(2a)$ when $a>0$. The trader's information is a
filtration $(\dfG_t)$ to which $\mu$, $Q$ and her private randomisation
are adapted and in which $W$ and $B$ are Brownian motions. A
\emph{profile} is a $\dfG$-progressive order rate $x$ with
$\E\int_0^Hx_t^2\,dt<\infty$ for every $H$, priced by $p$. We write
$\hat x_t=\E[x_t\mid\FQ_t]$ and $I_t=\sz^{-1}(Q_t-\int_0^t\hat x_s\,ds)$
for the innovation, which is an $\FQ$-Brownian motion
\citep{fujisakikallianpurkunita1972}.

\subsection{Two-world profiles}

\paragraph{Tracker.} Fix $\varepsilon>0$ and $0<h_0\le1/(4\Sigma)$ with
$2\varepsilon^2<\gamma_0$ and $4a\varepsilon^2<\Sigma$. The gain
$\beta_t\in\{0,\sz\varepsilon^{-2}h_0^{-1/2}\}$ and the variance
$\gamma_t$ are the deterministic functions defined by
\[
 \dot\gamma=A(\gamma)-\frac{\beta^2\gamma^2}{\sz^2},
\]
with $\beta$ switched on at time zero and whenever $\gamma$ reaches
$2\varepsilon^2$ from below, and switched off when $\gamma$ reaches
$\varepsilon^2$. Let $\mathfrak B=\{t:\beta_t>0\}$ and
$\psi_t=\beta_t^2\gamma_t/\sz^2$. The public estimate is
\begin{equation}\label{df:eq:Yhat}
 d\hat Y_t=-a\hat Y_t\,dt+\frac{\beta_t\gamma_t}{\sz^2}\,dQ_t,\qquad\hat Y_0=p_0 .
\end{equation}
By Lemma~\ref{gf:lem:descent} (whose proof uses only $a\ge0$) each
descent after the first lasts at most $2h_0\varepsilon^2$ and costs at
most $N_*=4\sqrt{2/\pi}\,\vk\sz\varepsilon\sqrt{h_0}$; each rise lasts
between $\varepsilon^2/\Sigma$ and $\varepsilon^2/(\Sigma-4a\varepsilon^2)$;
and $\gamma_t\le2\varepsilon^2$ after the first descent.

\begin{lemma}[one descent]\label{df:lem:descent}
Over one complete descent from $2\varepsilon^2$ to $\varepsilon^2$,
\[
 \ln2\ \le\int\psi_t\,dt\ \le\ \ln2+2\Sigma h_0,\qquad
 \int\frac{\beta_t^2}{\sz^2}\,dt\ \le\ \frac{1+4\Sigma h_0}{2\varepsilon^2},\qquad
 \int\beta_t\,dt\le2\sz\sqrt{h_0}.
\]
\end{lemma}

\begin{proof}
From the variance equation, $\psi=(A(\gamma)-\dot\gamma)/\gamma$ and
$\beta^2/\sz^2=(A(\gamma)-\dot\gamma)/\gamma^2$. Hence
$\int\psi=\ln2+\int A(\gamma)/\gamma\,dt$ and
$\int\beta^2/\sz^2=1/(2\varepsilon^2)+\int A(\gamma)/\gamma^2dt$, with
$0\le A(\gamma)\le\Sigma$, $\gamma\ge\varepsilon^2$ and a duration of at
most $2h_0\varepsilon^2$. The last bound is the gain times the duration.
\end{proof}

\paragraph{Coins and decoy orders.} Time is divided into cycles
$[jP,(j+1)P)$, $j\ge0$, and $\varepsilon$ is so small that the first
descent ends before time $P$. At the start of cycle $j\ge1$ the trader
draws a private coin $c_j\in\{0,1\}$ with $\Pp(c_j=1)=q\in(0,1)$,
independent of everything else; $c_0=0$. Let
$\lambda=\ln((1-q)/q)$. A \emph{decoy order} for cycle $j$ is a bounded
process $\Delta_j$, a nonanticipating functional of the path of $Q$, that
vanishes outside cycle $j$. With it come the \emph{offset}
\begin{equation}\label{df:eq:delta}
 \dot\delta_j=-a\delta_j-\frac{\beta\gamma}{\sz^2}\,\Delta_j,\qquad\delta_j(jP)=0 ,
\end{equation}
and the log-likelihood ratio and posterior weight
\begin{equation}\label{df:eq:ell}
 \ell_j(t)=-\lambda+\int_{jP}^t\frac{\Delta_j}{\sz^2}\,dQ-\int_{jP}^t\frac{\Delta_j^2}{2\sz^2}\,ds,
 \qquad w_j(t)=\frac1{1+e^{-\ell_j(t)}} ,
\end{equation}
both functionals of $Q$, frozen after the cycle. The decoy order is
\emph{retracted} if $\delta_j((j+1)P)=0$ almost surely. The order rate
of a \emph{two-world profile} is, for $t$ in cycle $j$,
\begin{equation}\label{df:eq:x}
 x_t=\beta_t\bigl(\mu_t-\hat Y_t-c_j\delta_j(t)\bigr)+c_j\,\Delta_j(t),
\end{equation}
with every decoy order retracted. In an honest cycle ($c_j=0$) the trader
tracks the fundamental by cheap bursts, as in the maintenance phase of
Theorem~\ref{gf:thm:zero}. In a decoy cycle she adds the order
$\Delta_j$, and tracks around the price that the market would quote if it
knew the coin.

\begin{lemma}[two-world posterior]\label{df:lem:two}
For a two-world profile there is a weak solution of the closed loop with
$dQ=x\,dt+\sz\,dB$, coins independent of $(\mu_0,W,B)$ and
$B$ independent of $(\mu_0,W)$. In it, for every $t$ in a cycle
$j\ge1$:
\begin{enumerate}[label=(\roman*)]
\item given $\FQ_t$ the coins are independent, and
$\Pp(c_i=1\mid\FQ_t)=w_i(t)$ for $i\le j$;
\item given $\FQ_t$ and the coins, $\mu_t\sim N\bigl(\hat Y_t+c_j\delta_j(t),\gamma_t\bigr)$;
\item $p_t=\hat Y_t+w_j(t)\,\delta_j(t)$, and with $r_j=1-w_j$,
\[
 \E[e_t^2\mid\FQ_t]=\gamma_t+w_jr_j\,\delta_j^2,\qquad
 \E[x_te_t\mid\FQ_t]=\beta_t\gamma_t+w_jr_j\,\Delta_j\delta_j ;
\]
\item $\E[|x_t|\mid\FQ_t]\ge\beta_t\sqrt{2\gamma_t/\pi}$,
$\E[|x_t|\mid\FQ_t]\le\beta_t\sqrt{2\gamma_t/\pi}+w_j|\Delta_j|$, and
$\E[|x_t|\mid\FQ_t]=w_j|\Delta_j|$ when $\beta_t=0$;
\item for every coin sequence $h$ with $\Pp(c=h)>0$ on the cycles up to
$t$, under $\Pp^h=\Pp(\,\cdot\mid c=h)$ the process
$\bar I^h=\sz^{-1}(Q-\int h_j\Delta_j\,ds)$ is an $\FQ$-Brownian motion,
and in a cycle with $h_j=1$
\begin{equation}\label{df:eq:ell1}
 d\ell_j=\frac{\Delta_j^2}{2\sz^2}\,dt+\frac{\Delta_j}{\sz}\,d\bar I^h .
\end{equation}
\end{enumerate}
\end{lemma}

\begin{proof}
\emph{Existence.} Let $\Pp^0$ be a law under which $\mu$ is the
Ornstein--Uhlenbeck process with the given initial law, the coins have
the stated law, $Q/\sz$ is a Brownian motion, and the three are
independent. Define $\hat Y$, $\Delta_j$, $\delta_j$, $\ell_j$ as
functionals of $Q$ and $x$ by \eqref{df:eq:x}. On any bounded horizon $[0,H]$,
$\beta$, $\Delta_j$ and the gain in \eqref{df:eq:Yhat} are bounded, so
$\sup_{t\le H}|\mu_t|$, $\sup_{t\le H}|\hat Y_t|$ and
$\sup_{t\le H}|\delta_j(t)|$ have Gaussian tails and the exponential $Z$
of $\sz^{-2}\int x\,dQ-\tfrac12\sz^{-2}\int x^2ds$ is a martingale by
Novikov's condition on short time slices
\citep[Corollary~3.5.14]{karatzasshreve1991}, as in
Lemma~\ref{cl:lem:cg}, with $\E^{\Pp^0}[Z_H\mid\mu,\text{coins}]=1$.
Because $(Z_H)_{H>0}$ is a martingale, the measures
$d\Pp|_{[0,H]}=Z_H\,d\Pp^0|_{[0,H]}$ are consistent across $H$ (defining
a single law $\Pp$ on $[0,\infty)$ on the canonical path space) and leave
the law of $(\mu,\text{coins})$ unchanged; under $\Pp$ the process
$B=\sz^{-1}(Q-\int x\,ds)$ is a Brownian motion in the filtration
generated by $\mu$, all coins and $Q$, independent of $(\mu_0,W)$ and of
the coins.

\emph{Conditional law given the coins.} Fix $h$. Under $\Pp^h$ the
observation drift is $\beta_t\mu_t+A_0(t,Q)$ with
$A_0=-\beta(\hat Y+h_j\delta_j)+h_j\Delta_j$ a functional of the observed
path, so the system is conditionally Gaussian. By
\citet[Chapters~11 and~12]{liptsershiryaev2001b} the conditional law of
$\mu_t$ given $\FQ_t$ is $N(m^h_t,\gamma_t)$ with
\[
 dm^h=-am^h\,dt+\frac{\beta\gamma}{\sz^2}\Bigl(dQ-\bigl[\beta(m^h-\hat Y-h_j\delta_j)+h_j\Delta_j\bigr]dt\Bigr)
\]
and the variance equation of the tracker. The difference
$\vartheta=m^h-\hat Y-h_j\delta_j$ satisfies, by \eqref{df:eq:Yhat} and
\eqref{df:eq:delta},
$\dot\vartheta=-(a+\psi)\vartheta$ inside each cycle. It vanishes at
time zero and is continuous across cycle boundaries because every decoy
order is retracted. Hence $\vartheta=0$, which is (ii), and
$\E^h[x_t\mid\FQ_t]=h_j\Delta_j(t)$. The innovation theorem gives the
first statement of (v), and \eqref{df:eq:ell1} is \eqref{df:eq:ell} with
$dQ=h_j\Delta_j\,dt+\sz\,d\bar I^h$.

\emph{Coins.} Under $\Pp^h$ the path $Q$ solves
$dQ=h_j\Delta_j(Q)\,dt+\sz\,d\bar I^h$ with a bounded nonanticipating
drift. By Girsanov's theorem its law on $[0,t]$ has the density
\[
 \rho^h_t=\exp\Bigl(\sum_ih_i\Bigl[\int_0^t\frac{\Delta_i}{\sz^2}\,dQ-\int_0^t\frac{\Delta_i^2}{2\sz^2}\,ds\Bigr]\Bigr)
 =\prod_i\exp\bigl(h_i(\ell_i(t)+\lambda)\bigr)
\]
with respect to the law of $\sz$ times a Brownian motion. Bayes' rule on
the finitely many coin sequences up to time $t$ gives a posterior
proportional to $\prod_iq^{h_i}(1-q)^{1-h_i}e^{h_i(\ell_i+\lambda)}$, a
product, with marginal odds $e^{\ell_i}$. This is (i).

\emph{Moments.} By (i) and (ii), $p_t=\hat Y_t+w_j\delta_j$. Given the
coins, $e_t=n_t+(c_j-w_j)\delta_j$ and
$x_t=\beta_tn_t+c_j\Delta_j$, where $n_t=\mu_t-\hat Y_t-c_j\delta_j$ is
$N(0,\gamma_t)$ given $\FQ_t$ and the coins. Averaging over $c_j$ with
weights $r_j,w_j$ gives (iii). For (iv),
$\E|\beta n+\Delta|\ge\E|\beta n|$ by symmetry of $n$, and
$|\beta n+\Delta|\le\beta|n|+|\Delta|$.
\end{proof}

\begin{remark}[what retraction buys]\label{df:rem:retract}
In the mirror decoy of Section~\ref{cl:sec} the separation created in a
decoy cycle is never taken back. It decays at the rate $a$, the coin has
to be disclosed by a separate burst, and the estimates carry residual
terms from all earlier cycles. Here the offset returns to zero exactly,
so the conditional means of all coin histories coincide at the end of the
cycle, the likelihood ratio of a coin involves only the order flow of its
own cycle, and the posterior of the past coins never enters a price. The
market need not learn the coin at all. This is why the construction works
without mean reversion. Randomisation or wrong-way trading by an informed
trader to blur what the market learns is known from disclosure,
manipulation and back-running models
\citep{huddarthugheslevine2001,chakrabortyyilmaz2004jet,chakrabortyyilmaz2004jfm,backbaruch2004,yangzhu2020},
with an analogue in covert communication over Gaussian channels
\citep{bashgoeckeltowsley2013}; we are not aware of a prior result that
uses private randomisation to remove every linear floor between pricing
error and profit or to reach the rate $F/\ln(1/F)$.
\end{remark}

\subsection{The push decoy}

\paragraph{Construction.} Let $q\in(0,\tfrac12)$, $E>0$ and
$T_b,T_h,T_r>0$ with $P=T_b+T_h+T_r$. Cycle $j$ consists of a
\emph{build} $[jP,jP+T_b)$, a \emph{hold} $[jP+T_b,jP+T_b+T_h)$ and a
\emph{return} $[jP+T_b+T_h,(j+1)P)$. The decoy order is
\[
 \Delta_j=\beta\,u_j+\eta,\qquad\beta\eta=0 ,
\]
with a deterministic bias $u_j$ equal to $u_1^{(j)}>0$ in the build, to
zero in the hold and to $-u_2^{(j)}<0$ in the return, where
\begin{align*}
 u_1^{(j)}&=\frac{E}{\Psi_b},&\Psi_b&=\int_{\rm build}e^{-a(jP+T_b-s)}\psi_s\,ds,\\
 u_2^{(j)}&=\frac{E\,e^{-a(T_h+T_r)}}{\Psi_r},&\Psi_r&=\int_{\rm return}e^{-a((j+1)P-s)}\psi_s\,ds .
\end{align*}
Since $\beta\eta=0$, \eqref{df:eq:delta} reads
$\dot\delta_j=-a\delta_j-\psi u_j$, a deterministic equation, and the
choice of $u_1,u_2$ gives $\delta_j(jP+T_b)=-E$,
$\delta_j(t)=-Ee^{-a(t-jP-T_b)}$ in the hold, and $\delta_j((j+1)P)=0$:
the push is retracted. The harvest is
\[
 \eta_t=-M\,\dfone\{t\in\mathcal W_j,\ t<\theta_j\},\qquad
 M=\sz\sqrt{\frac{\lambda}{2T_h}},\qquad\theta_j=\inf\{t\ge jP:\ell_j(t)\ge0\},
\]
with the window $\mathcal W_j=[jP+T_b,jP+T_b+T_h)\setminus\mathfrak B$.
The likelihood cost of the build is the deterministic number
\[
 \Lambda_b=\frac12\int_{\rm build}\frac{\beta^2u_j^2}{\sz^2}\,ds .
\]
In words: in a decoy cycle the trader biases her tracking bursts by a
small amount $u_1$, which moves the price away from the fundamental by
$E$ during the build; she sells at the constant rate $M$ during the hold
for as long as the market gives the decoy a probability below one half;
and she biases the bursts of the return the other way until the price is
back. In an honest cycle she only tracks.

\begin{theorem}[push decoy]\label{df:thm:push}
Let $a\ge0$, $q\in(0,\tfrac12)$, $\lambda=\ln((1-q)/q)$, and let
$E,T_b,T_h,T_r>0$ satisfy
\begin{equation}\label{df:eq:cond}
 E\,e^{-aT_h}>2\vk,\qquad
 \Lambda^*:=\frac{E^2e^{2aT_b}}{4\ln^22\,\Sigma\,T_b}<\frac\lambda4 .
\end{equation}
For every $\delta_0>0$ there are tracking parameters
$(\varepsilon,h_0)$ for which the push decoy satisfies
\begin{align}
 \limsup_{H\to\infty}V_H&\le q\,E^2e^{2aT_b}+\delta_0,\label{df:eq:V}\\
 \liminf_{H\to\infty}\Pi_H&\ge q\,\sz\sqrt{\frac{\lambda T_h}{2}}\;
 \frac{\tfrac12Ee^{-aT_h}-\vk}{P}\,\bigl(1-e^{-\lambda/8}\bigr)-\delta_0 .\label{df:eq:Pi}
\end{align}
\end{theorem}

\begin{proof}
Let $n_b$ and $n_r$ be the numbers of complete descents inside the build
and the return of a cycle $j\ge1$. A burst period is at most
$\tau=\varepsilon^2/(\Sigma-4a\varepsilon^2)+2h_0\varepsilon^2$, so
$n_b\ge T_b/\tau-1$ and $n_r\ge T_r/\tau-1$; both tend to infinity as
$\varepsilon\to0$, and $n_b\varepsilon^2\to\Sigma T_b$ when also
$h_0\to0$.

\emph{Likelihood cost.} By Lemma~\ref{df:lem:descent},
$\Psi_b\ge e^{-aT_b}n_b\ln2$, and the build contains at most $n_b+2$
descents or parts of descents, so
\[
 \Lambda_b\le\frac{E^2e^{2aT_b}}{2n_b^2\ln^22}\cdot\frac{(n_b+2)(1+4\Sigma h_0)}{2\varepsilon^2}
 \ \longrightarrow\ \Lambda^*\qquad(\varepsilon,h_0\to0).
\]
By \eqref{df:eq:cond} we may take $\Lambda_b\le\lambda/4$.

\emph{Offset.} In the build
$|\delta_j(t)|\le u_1\int_{\rm build}\psi\le Ee^{aT_b}$. In the hold
$|\delta_j|\le E$. In the return $e^{at}\delta_j(t)$ is nondecreasing and
ends at zero, so $|\delta_j|\le E$.

\emph{Variance.} $\hat Y_t$ is $\FQ_t$-measurable, so by
Lemma~\ref{df:lem:two}(ii)
$\E e_t^2\le\E(\mu_t-\hat Y_t)^2=\gamma_t+q\,\delta_j(t)^2
\le2\varepsilon^2+qE^2e^{2aT_b}$ after the first descent. This is
\eqref{df:eq:V} once $2\varepsilon^2\le\delta_0$.

\emph{Bursts.} For $t\in\mathfrak B$, $\eta=0$ and $\Delta_j=\beta u_j$.
By Lemma~\ref{df:lem:two}(iii),(iv) and $\beta\gamma\ge0$,
\[
 \E[w_t\mid\FQ_t]\ge-\vk\beta\sqrt{2\gamma/\pi}-w_j\,\beta|u_j|\,\bigl(|\delta_j|+\vk\bigr),
\]
and $\E w_j(t)=q$. The first term costs at most $N_*$ per descent and
there are at most $1+\Sigma P/\varepsilon^2$ descents per cycle. For the
second, by Lemma~\ref{df:lem:descent},
$\int_{\rm build}\beta u_1\le u_1(n_b+2)\,2\sz\sqrt{h_0}
\le6\sz\sqrt{h_0}\,Ee^{aT_b}/\ln2$ for $n_b\ge1$, and in the same way
$\int_{\rm return}\beta u_2\le6\sz\sqrt{h_0}\,E/\ln2$. The bursts
therefore lower the profit of a cycle by at most
\[
 4\sqrt{2/\pi}\,\vk\sz\sqrt{h_0}\,(\Sigma P/\varepsilon+\varepsilon)
 +12\,q\,\sz\sqrt{h_0}\,E\,e^{aT_b}\,(Ee^{aT_b}+\vk)/\ln2 .
\]

\emph{Harvest.} For $t\in\mathcal W_j$, $\beta_t=0$ and, by
Lemma~\ref{df:lem:two}(iii),(iv),
\[
 \E[w_t\mid\FQ_t]=w_j\bigl(r_j\,\eta\,\delta_j-\vk|\eta|\bigr)
 =M\,\dfone\{t<\theta_j\}\,w_j\bigl(r_j|\delta_j|-\vk\bigr)
 \ge M\,\dfone\{t<\theta_j\}\,w_j\bigl(\tfrac12Ee^{-aT_h}-\vk\bigr),
\]
because $\eta$ and $\delta_j$ are both negative, $r_j>\tfrac12$ before
$\theta_j$, and $|\delta_j|\ge Ee^{-aT_h}$ in the hold. Since
$\{t<\theta_j\}\in\FQ_t$,
$\E[w_j\dfone\{t<\theta_j\}]=q\,\Pp(t<\theta_j\mid c_j=1)$. By
\eqref{df:eq:ell1}, in a decoy cycle and up to the end of the hold,
$\ell_j=-\lambda+D+N$ with a drift
$D\le\Lambda_b+M^2T_h/(2\sz^2)\le\lambda/2$ and a continuous martingale
$N$ with $\langle N\rangle\le2\Lambda_b+M^2T_h/\sz^2\le\lambda$. The
exponential martingale inequality gives
$\Pp^h(\theta_j\le jP+T_b+T_h)\le\Pp^h(\sup N\ge\lambda/2)\le e^{-\lambda/8}$
for every $h$ with $h_j=1$. The window has measure at least
$T_h(1-2\Sigma h_0)-2h_0\varepsilon^2$. The harvest of one cycle
therefore earns at least
\[
 q\,M\,\bigl(\tfrac12Ee^{-aT_h}-\vk\bigr)\bigl(1-e^{-\lambda/8}\bigr)
 \bigl(T_h(1-2\Sigma h_0)-2h_0\varepsilon^2\bigr).
\]

\emph{Conclusion.} Outside $\mathfrak B\cup\mathcal W_j$ the order rate
is zero. Divide by $P$ and use $MT_h=\sz\sqrt{\lambda T_h/2}$. Take
$\varepsilon$ small and then $h_0$ small compared with $\varepsilon^2$;
all terms other than the leading one are then below $\delta_0$.
\end{proof}

\begin{corollary}[the rate $F/\ln(1/F)$, for $a\ge0$]\label{df:cor:log}
Let $a\ge0$. There are $F_2>0$ and $C<\infty$, depending on
$(a,\Sigma,\sz,k)$, such that for every $F\in(0,F_2)$ there is a
privately randomised adapted profile with exact Bayesian pricing and
capacity on demand for which $\Pi\ge F$ and
\[
 V\ \le\ \frac{C\,F}{\ln(1/F)} .
\]
One may take $C=18432\,\vk^2/(\sz\sqrt\Sigma\,\ln2)$. In particular, for
$a=0$ no bound $V\ge\underline\kappa F$ with $\underline\kappa>0$ holds
for all privately adapted profiles.
\end{corollary}

\begin{proof}
Put $E=4\vk$, $c_1=2E^2/(\Sigma\ln^22)$ and
$T_b=T_h=T_r=T=c_1/\lambda$. Let $\lambda_0\ge8$ be so large that
$aT\le\tfrac14\ln2$ for $\lambda\ge\lambda_0$. Then
$\Lambda^*=\lambda e^{2aT}/8<\lambda/4$,
$\tfrac12Ee^{-aT}-\vk\ge(2^{3/4}-1)\vk\ge\vk/2$ and
$1-e^{-\lambda/8}\ge\tfrac12$, so \eqref{df:eq:cond} holds and the
leading term of \eqref{df:eq:Pi} is at least
\[
 q\,\sz\sqrt{\frac{\lambda}{2T}}\cdot\frac{\vk}{12}
 =2c_2\,q\lambda,\qquad c_2=\frac{\sz\vk}{24\sqrt{2c_1}}=\frac{\sz\sqrt\Sigma\,\ln2}{192} .
\]
Apply Theorem~\ref{df:thm:push} with
$\delta_0=\min\{c_2q\lambda,\ qE^2\}$: $\Pi\ge c_2q\lambda$ and
$V\le(\sqrt2+1)qE^2\le3qE^2$. The map $q\mapsto c_2q\lambda(q)$ is
continuous and increasing near zero and vanishes at zero, so for small
$F$ there is $q$ with $c_2q\lambda=F$ and $\lambda\ge\lambda_0$. Then
$V\le3E^2F/(c_2\lambda)$, and
$\lambda\ge\ln(1/q)-\ln2\ge\tfrac12\ln(1/F)$ for small $F$ because
$q\le F/c_2$. This gives the bound with
$C=6E^2/c_2=6\cdot16\,\vk^2\cdot192/(\sz\sqrt\Sigma\,\ln2)$.
\end{proof}

Logarithmic factors also appear in the error of filters for slowly
switching finite-state chains observed in white noise, where the optimal
error is of order $\varepsilon\ln(1/\varepsilon)$ in the switching rate
$\varepsilon$ \citep{khasminskiizeitouni1996,chigansky2006}; there the
logarithm is the delay in detecting a switch and multiplies the error,
whereas here it divides the variance and comes from the likelihood
budget of a rare decoy.

\begin{remark}[constants]\label{df:rem:const}
The constant of the proof is far from the truth, because the proof gives
the harvest half of the budget, the build a quarter, and takes
$E=4\vk$. With the parameters optimised numerically the product
$\lambda V/\Pi$ is about $1.8$ at the benchmark for $\lambda$ between
$70$ and $150$ (Section~\ref{df:sec:num}), against $20.4$ for the
parameters of the proof. The push decoy needs less variance than the
Gaussian burst optimum $F/\ell_G$ from about $q=10^{-2}$ on, and less
than the mirror decoy of Corollary~\ref{cl:cor:o2} from about
$q=10^{-5}$ on. For larger $q$ the mirror decoy is better: its build is
free of likelihood cost, and a small budget is better spent on the
harvest alone.
\end{remark}

\subsection{What limits the rate}

The construction pays for two things with likelihood: the creation of the
error and the harvest. Each of the two has a general form.

\begin{proposition}[speed limit, all profiles]\label{df:prop:speed}
Let a profile be given, $s<t$, $T=t-s$, and let $\xi_T$ be a centred
Gaussian variable with variance $\Sigma\int_0^Te^{-2ar}dr\le\Sigma T$,
independent of $e_s$. For every even convex $\phi:\mathbb R\to[0,\infty)$,
\[
 \E\,\phi(e_t)\ \le\ \E\,\phi\bigl(2(e^{-aT}e_s+\xi_T)\bigr).
\]
In particular
\[
 \E\bigl(|e_t|-\vk\bigr)^+\ \le\ \tfrac12\,\E\bigl(4|e_s|-\vk\bigr)^++2\sqrt{\Sigma T}\,
 \exp\Bigl(-\frac{\vk^2}{32\,\Sigma T}\Bigr).
\]
\end{proposition}

\begin{proof}
Put $D=\mu_t-e^{-aT}p_s=e^{-aT}e_s+\xi_T$ with
$\xi_T=\sqrt\Sigma\int_s^te^{-a(t-r)}dW_r$, which is independent of
$\dfG_s$. Since $p_s$ is $\FQ_t$-measurable,
$e_t=D-\E[D\mid\FQ_t]$. By convexity, evenness and Jensen's inequality,
\[
 \phi(e_t)\le\tfrac12\phi(2D)+\tfrac12\phi\bigl(2\E[D\mid\FQ_t]\bigr)
 \le\tfrac12\phi(2D)+\tfrac12\E[\phi(2D)\mid\FQ_t].
\]
Take expectations. For the second statement use
$(2|u+v|-\vk)^+\le\tfrac12(4|u|-\vk)^++\tfrac12(4|v|-\vk)^+$ and, for a
standard normal $Z$ and $c\ge0$, $\E(|Z|-c)^+\le e^{-c^2/2}$.
\end{proof}

The second inequality says that an error above $\vk$ that was below
$\vk/4$ a time $T$ earlier has mass at most
$2\sqrt{\Sigma T}\exp(-\vk^2/(32\Sigma T))$. No strategy, with any
private randomisation and any manipulation of the price, creates errors
of size $\vk$ faster than a diffusion with variance rate $4\Sigma$ would.
A state of probability $\pi$ in which the error exceeds $\vk$ needs a
time of order at least $\vk^2/(\Sigma\ln(1/\pi))$ to form. The push
decoy forms it in that time.

\begin{lemma}[Gaussian coupling]\label{df:lem:coupling}
Let $X\ge0$ with $0<\E X^2<\infty$ and let $Z$ be standard normal on the
same probability space, with any dependence. Then
\[
 \E[XZ]\le\E X\,\sqrt{2\ln\frac{\E X^2}{(\E X)^2}} .
\]
\end{lemma}

\begin{proof}
Let $f=X/\E X$ and $L=\E[f\ln f]$. For $\theta>0$, Jensen's inequality
under the probability $f\,d\Pp$ gives
$\E[f(\theta Z-\ln f)]\le\ln\E[e^{\theta Z}]=\theta^2/2$, so
$\E[fZ]\le\theta/2+L/\theta$, and again by Jensen
$L\le\ln\E[f^2]=\ln(\E X^2/(\E X)^2)$. Choose $\theta=\sqrt{2L}$ if
$L>0$; if $L=0$ let $\theta\downarrow0$.
\end{proof}

\begin{proposition}[harvest against a frozen signal, all profiles]\label{df:prop:frozen}
Let a profile be given, $s<t$, and let $S\ge0$ be a square-integrable
$\dfG_s$-measurable variable with $\E S>0$ (if $S=0$ almost surely all
terms below vanish). Then
\[
 \E\Bigl[S\int_s^t(x_r-\hat x_r)\,dr\Bigr]=\sz\,\E\bigl[S\,(I_t-I_s)\bigr]
 \le\sz\sqrt{t-s}\ \E S\ \sqrt{2\ln\frac{\E S^2}{(\E S)^2}} .
\]
For $S=\dfone_G$ with $\Pp(G)=\pi$ the right side is
$\pi\,\sz\sqrt{2(t-s)\ln(1/\pi)}$.
\end{proposition}

\begin{proof}
$dI=dB+\sz^{-1}(x-\hat x)\,dt$, and $\E[S(B_t-B_s)]=0$ because $B$ is a
$\dfG$-Brownian motion. The increment $I_t-I_s$ is normal with variance
$t-s$, because $I$ is an $\FQ$-Brownian motion. Apply
Lemma~\ref{df:lem:coupling}.
\end{proof}

This is the harvest budget in a form that does not refer to any
likelihood ratio: on an event of probability $\pi$ that is known to the
trader at time $s$, the surprise in her orders over the next $T$ units of
time is at most $\sz\sqrt{2T\ln(1/\pi)}$ on average. The hold of the push
decoy uses half of this.

\begin{proposition}[accounting in two-world profiles]\label{df:prop:acct}
Consider a two-world profile and a cycle $j\ge1$. Write
$\Lambda_t=\frac12\int_{jP}^t\Delta_j^2/\sz^2\,ds$, $r=1-w_j$, and
$\E^1$ for the expectation given $c_j=1$.
\begin{enumerate}[label=(\alph*)]
\item \emph{Speed.} For $jP\le s<t$, pathwise,
$\bigl|\delta_j(t)-e^{-a(t-s)}\delta_j(s)\bigr|^2
\le2\bigl(\Sigma(t-s)+\gamma_s-\gamma_t\bigr)(\Lambda_t-\Lambda_s)$.
\item \emph{Budget.} $r$ is a supermartingale under $\Pp(\,\cdot\mid c_j=1)$, and
$\E^1\int_{jP}^tr\,d\Lambda\le\lambda+2\ln2$ for $\lambda\ge0$.
\item \emph{Revenue.} The revenue $\mathcal R_j=\E\int w_jr\,\Delta_j\delta_j\,dt$
that the decoy order earns in the cycle and the excess variance
$\mathcal V_j=\E\int(\E[e_t^2\mid\FQ_t]-\gamma_t)\,dt
=q\,\E^1\int r\,\delta_j^2\,dt$ of the cycle satisfy
\[
 \mathcal R_j^2\ \le\ 2\sz^2\,(\lambda+2\ln2)\;q\;\mathcal V_j .
\]
\end{enumerate}
\end{proposition}

\begin{proof}
(a) By \eqref{df:eq:delta},
$\delta_j(t)-e^{-a(t-s)}\delta_j(s)=-\int_s^te^{-a(t-u)}\beta\gamma\sz^{-2}\Delta_j\,du$,
and by the Cauchy--Schwarz inequality its square is at most
$\int_s^t\beta^2\gamma^2/\sz^2\cdot\int_s^t\Delta_j^2/\sz^2$. The first
factor is $\int_s^t(A(\gamma)-\dot\gamma)\le\Sigma(t-s)+\gamma_s-\gamma_t$.

(b) By \eqref{df:eq:ell1}, under $\Pp^h$ with $h_j=1$,
$d\ell_j=d\Lambda+dN$ with $\langle N\rangle=2\Lambda$. Hence
$d(e^{-\ell_j})=-e^{-\ell_j}dN$, an $\FQ$-martingale under each $\Pp^h$
with $h_j=1$ because $\Delta_j$ is bounded, and therefore also under
their mixture $\Pp(\,\cdot\mid c_j=1)$ by averaging over $h_{-j}$; since
$r=g(e^{-\ell_j})$ with $g(y)=y/(1+y)$ concave, Jensen's inequality gives
the supermartingale property. Let
$\Phi'(\ell)=e^{-\ell}\ln(1+e^{\ell})\in(0,1]$, so that
$\Phi'+\Phi''=1/(1+e^{\ell})$. It\^o's formula gives
$d\Phi(\ell_j)=r\,d\Lambda+\Phi'(\ell_j)\,dN$, and therefore
$\E^1\int r\,d\Lambda=\E^1\Phi(\ell_j(t))-\Phi(-\lambda)
\le\int_{-\lambda}^\infty\Phi'\le\lambda+\int_0^\infty\Phi'=\lambda+2\ln2$.

(c) For an $\FQ$-adapted $f\ge0$, $\E[w_jf]=q\,\E^1f$. Hence
\[
 |\mathcal R_j|\le q\,\E^1\!\int r|\Delta_j||\delta_j|\,dt
 \le q\,\Bigl(\E^1\!\int r\Delta_j^2\,dt\Bigr)^{1/2}\Bigl(\E^1\!\int r\delta_j^2\,dt\Bigr)^{1/2},
\]
and $\E^1\int r\Delta_j^2\,dt=2\sz^2\E^1\int r\,d\Lambda$. The formula
for $\mathcal V_j$ is Lemma~\ref{df:lem:two}(iii).
\end{proof}

\begin{proposition}[the logarithm is sharp for deterministic push schedules]\label{df:prop:family}
Consider a two-world profile with $\Delta_j=\beta u_j+\eta$,
$\beta\eta=0$, a deterministic bias $u_j$ and any bounded
nonanticipating harvest $\eta$, and let $\lambda\ge0$. Let
$\mathcal P_j=\E\int w_j(r\,\eta\,\delta_j-\vk|\eta|)\,dt$ be the
profit of the harvest in cycle $j$ and $\mathcal V_j$ the excess
variance of the cycle. If $\mathcal P_j>0$, let
$t_1=\inf\{t:|\delta_j(t)|>\vk\}$, $\bar r_1=\E^1r(t_1)$ and
$\bar\gamma=\sup_{t\ge jP}\gamma_t$. Then
\[
 \mathcal V_j\ \ge\ \frac{\vk\,\sqrt{\bar r_1\,T_1}}{\sz\sqrt{2(\lambda+2\ln2)}}\;\mathcal P_j,\qquad
 T_1=\Bigl(\frac{\vk^2\,\bar r_1}{8\Sigma(\lambda+2\ln2)}-\frac{\bar\gamma}{\Sigma}\Bigr)^+ .
\]
In the limit of exact tracking, $\bar\gamma\to0$,
\[
 \frac{\mathcal V_j}{\mathcal P_j}\ \ge\ \frac{\vk^2\,\bar r_1}{4\,\sz\sqrt\Sigma\,(\lambda+2\ln2)} .
\]
\end{proposition}

\begin{proof}
Here $\delta_j$ and $\Lambda^b=\frac12\int\beta^2u_j^2/\sz^2$ are
deterministic, and $\Lambda=\Lambda^b+\Lambda^h$ with
$\Lambda^h=\frac12\int\eta^2/\sz^2$. A positive harvest flow requires
$r|\delta_j|>\vk$, hence $|\delta_j|>\vk$, so $t_1$ exists and the
harvest profit is earned on $\mathcal S=\{t\ge t_1:|\delta_j(t)|>\vk\}$.
Let $\bar r(t)=\E^1r(t)$, nonincreasing by
Proposition~\ref{df:prop:acct}(b), and
$v_{\mathcal S}=\int_{\mathcal S}\bar r\,\delta_j^2\,dt$. As in
Proposition~\ref{df:prop:acct}(c),
\[
 \mathcal P_j\le q\,\E^1\!\int_{\mathcal S}r|\eta||\delta_j|
 \le q\,\sqrt{2\sz^2(\lambda+2\ln2)}\,\sqrt{v_{\mathcal S}} .
\]
Let $t_0=\sup\{t<t_1:|\delta_j(t)|\le\vk/2\}$, which exists because
$\delta_j(jP)=0$. On $[t_0,t_1]$, $|\delta_j|\ge\vk/2$, and
Proposition~\ref{df:prop:acct}(a), in which only $\Lambda^b$ enters
because $\beta\eta=0$, gives
$\vk^2/4\le2(\Sigma(t_1-t_0)+\bar\gamma)(\Lambda^b_{t_1}-\Lambda^b_{t_0})$.
By Proposition~\ref{df:prop:acct}(b) and monotonicity of $\bar r$,
$\bar r_1(\Lambda^b_{t_1}-\Lambda^b_{t_0})\le\lambda+2\ln2$. Hence
$t_1-t_0\ge T_1$ and
$v_B=\int_{t_0}^{t_1}\bar r\,\delta_j^2\ge\tfrac14\vk^2\bar r_1T_1$.
Finally $\mathcal V_j/q\ge v_B+v_{\mathcal S}\ge2\sqrt{v_Bv_{\mathcal S}}$.
\end{proof}

For the push decoy of Theorem~\ref{df:thm:push},
$\bar r_1\ge\tfrac12(1-e^{-\lambda/8})$, so within deterministic push
schedules whose first profitable instant finds the market still
unconvinced the ratio of variance to harvest profit is of exact order
$1/\lambda$. The factor $\bar r_1$ cannot simply be dropped: a build
that spends more likelihood than $\lambda$ is detected on most paths, and
the profit is then earned on the paths on which the noise has hidden the
push. On those paths the effective prior of the decoy is smaller than
$q$ and the effective budget larger than $\lambda$.

\begin{remark}[the accounting for general profiles, and what is missing]\label{df:rem:missing}
Propositions~\ref{df:prop:speed} and~\ref{df:prop:frozen} suggest the
following accounting for an arbitrary profile. Profit requires
$|e|>\vk$. Let such states have probability $\pi$, so that
$V\ge\vk^2\pi$. A state of this kind takes a time
$T\gtrsim\vk^2/(\Sigma\ln(1/\pi))$ to form
(Proposition~\ref{df:prop:speed}), and while it lasts the trader's
surprise order is at most $\sz\sqrt{2T\ln(1/\pi)}$ per $T$
(Proposition~\ref{df:prop:frozen}), that is, a rate of at most
$\sz\sqrt{2\ln(1/\pi)/T}\lesssim\sz\sqrt{2\Sigma}\,\ln(1/\pi)/\vk$. This
gives $\Pi\lesssim C\,V\ln(1/V)$, the order of
Corollary~\ref{df:cor:log}.

This is not a proof. Proposition~\ref{df:prop:frozen} bounds the
correlation of the innovation with a signal that is frozen at time $s$,
and the profitable signal $\operatorname{sign}(e_r)(|e_r|-\vk)^+$ moves
during $[s,t]$, both through news and through the price. With
$g$ the odd extension of $e\mapsto(e-\vk/2)^+$ one has, for every
profile, $\E[w_t\mid\FQ_t]\le\E[(x_t-\hat x_t)\,g(e_t)\mid\FQ_t]$
(because $\E[\hat x_te_t\mid\FQ_t]=0$,
$\E[|x_t|\mid\FQ_t]\ge\tfrac12\E[|x_t-\hat x_t|\mid\FQ_t]$, and
$ye-\tfrac12\vk|y|\le y\,g(e)$ for all real $y,e$). Since
$(x-\hat x)\,dt=\sz(dI-dB)$ and $g(e)$ is $\dfG$-adapted and square
integrable,
$\Pi_H\le\sz H^{-1}\E\int_0^Hg(e_t)\,dI_t$, and
\[
 \E\int_s^tg(e_r)\,dI_r=\E\bigl[g(e_s)(I_t-I_s)\bigr]
 +\E\int_s^t\bigl(g(e_r)-g(e_s)\bigr)dI_r .
\]
The first term is controlled by Proposition~\ref{df:prop:frozen}. A
bound of the second term by the variance and a power of
$\ln(1/V)$, uniform over profiles, is the missing step. The
It\^o--Tanaka identity of Lemma~\ref{ca:lem:tanaka} controls the
corresponding quantity weighted by the price impact, which is small
exactly in the states that matter here. We therefore state the order
$F/\ln(1/F)$ as a conjecture for the infimum over all privately adapted
profiles; what is proved is the upper bound, the two general
inequalities, and the lower bound of
Proposition~\ref{df:prop:family} inside the family.
\end{remark}

\begin{remark}[why a power $F^{1+\varsigma}$ is not to be expected]\label{df:rem:power}
For the two-state fundamental of Theorem~\ref{ca:thm:tele} the order is
$F^2/\ln(1/F)$ because a jump creates a separation of fixed size in no
time. Proposition~\ref{df:prop:speed} excludes this for a Gaussian
fundamental for every strategy: errors above $\vk$ on a set of
probability $\pi$ cannot be created faster than in a time of order
$\vk^2/(\Sigma\ln(1/\pi))$, and while they exist they cost variance. The
push decoy already reaches this speed, so a further gain would have to
come from the harvest, where Proposition~\ref{df:prop:frozen} caps the
rate at $\sqrt{\ln(1/\pi)}$ per square root of time.
\end{remark}

\subsection{Incentives}

A \emph{price rule} is a nonanticipating functional $\mathfrak p$ of the
order flow; the price is $p_t=\mathfrak p_t(Q)$. The payoff of a strategy
$x'$ against $\mathfrak p$ is
\[
 J(x';\mathfrak p)=\liminf_{H\to\infty}\frac1H\,\E\int_0^H\bigl[x'_t(\mu_t-\mathfrak p_t(Q'))-\vk|x'_t|\bigr]dt,
 \qquad dQ'=x'\,dt+\sz\,dB .
\]
A profile $x$ with its Bayesian price rule $\mathfrak p$ is an
\emph{equilibrium} if $J(x;\mathfrak p)\ge J(x';\mathfrak p)$ for every
admissible $x'$. This is the equilibrium notion of the capacity game with
capacity on demand: the market prices by Bayes' rule given the strategy
it expects, and the trader, who takes the price rule as given, has no
profitable deviation.

\begin{proposition}[no silent mispriced states in equilibrium]\label{df:prop:zero}
Let $x$ be a profile with price rule $\mathfrak p$, and let
$\mathcal Z$ be a $\dfG$-predictable set on which the price rule is
insensitive to orders: for every bounded $\dfG$-predictable $y$ that
vanishes outside $\mathcal Z$,
$\mathfrak p_t(Q+\int_0^\cdot y\,ds)=\mathfrak p_t(Q)$ for all $t$,
almost surely. If $J(x;\mathfrak p)>-\infty$ and
\[
 m=\liminf_{H\to\infty}\frac1H\,\E\int_0^H\dfone_{\mathcal Z}(t)\,(|e_t|-\vk)^+\,dt>0 ,
\]
then $\sup_{x'}J(x';\mathfrak p)=\infty$, and $x$ is not an equilibrium.
\end{proposition}

\begin{proof}
Take $p$ in its c\`adl\`ag version so that $e_{t-}$ is
$\dfG$-predictable and $e_{t-}=e_t$ for almost every $t$. For $X>0$ let
$x'_t=x_t+X\operatorname{sign}(e_{t-})\dfone_{\mathcal Z}(t)\dfone\{|e_{t-}|>\vk\}$. The
prices, and hence $e$, are unchanged path by path, and for almost every
$t$ one has
$x'_te_t-\vk|x'_t|\ge x_te_t-\vk|x_t|+X\dfone_{\mathcal Z}(t)(|e_t|-\vk)^+$. Therefore
$J(x';\mathfrak p)\ge J(x;\mathfrak p)+Xm$.
\end{proof}

\begin{corollary}\label{df:cor:silent}
None of the following profiles is an equilibrium, and against each of
their price rules the trader's payoff is unbounded: the Gaussian burst
schedule of Theorem~\ref{gf:thm:zero}, the clockless rule of
Theorem~\ref{cl:thm:clockless}, the mirror decoy of
Theorem~\ref{cl:thm:decoy}, and the push decoy of
Theorem~\ref{df:thm:push}.
\end{corollary}

\begin{proof}
Each of the four profiles has bounded time-averaged second moment, so
$J(x;\mathfrak p)>-\infty$. In each of them there are intervals on which the gain is zero, no
harvest is prescribed and no switching rule reads the order flow: the
silent rises of the three calendar profiles, and the ramp of the
clockless rule, whose length is deterministic and at whose end the
counter $\zeta$ is reset. There the
price rule does not depend on the order flow, and the error has a
conditionally Gaussian component of positive variance, so
$\E(|e_t|-\vk)^+>0$. For the push decoy there is a second and larger set:
on $\mathcal W_j\cap[\theta_j,\infty)$ one has $\beta=0$ and $\eta=0$, so
neither $\hat Y$ nor $\ell_j$ reacts to orders, while $w_j=\tfrac12$ and
the conditional mean of $|e|$ is at least $\tfrac12Ee^{-aT_h}>\vk$ in
both branches of the coin: the price is too high by
$\tfrac12|\delta_j|$ in a decoy cycle and too low by the same amount in
an honest one.
\end{proof}

A price that does not react to orders is the cause, and it is not an
accident of the constructions. The burst profiles keep the variance small
at a negligible capacity cost precisely by concentrating all learning in
short intervals of very high gain, and the decoys earn their profit
precisely in states in which the market attributes the order flow to
noise.

\begin{proposition}[the coin is not incentive compatible]\label{df:prop:fake}
In the push decoy of Theorem~\ref{df:thm:push}, let $G_1$ and $G_0$ be
the expected profits of one cycle $j\ge1$ in the decoy branch and in the
honest branch. They do not depend on the other coins, and with
$2\varepsilon^2<4k/\pi$:
\begin{enumerate}[label=(\roman*)]
\item $G_0=\int_{\rm cycle}\beta\sqrt\gamma\,(\sqrt\gamma-\vk\sqrt{2/\pi})\,dt<0$;
\item $G_1\ge M\bigl(\tfrac12Ee^{-aT_h}-\vk\bigr)\bigl(1-e^{-\lambda/8}\bigr)\bigl(T_h(1-2\Sigma h_0)-2h_0\varepsilon^2\bigr)-\rho$,
where $\rho\to0$ as $\varepsilon\to0$ and then $h_0\to0$;
\item the strategy that sets $c_j=1$ in every cycle and otherwise follows
the profile has payoff $G_1/P$ against the price rule of the profile,
while the profile has payoff $(qG_1+(1-q)G_0)/P$.
\end{enumerate}
For the parameters of Corollary~\ref{df:cor:log} the deviation
multiplies the profit by more than $1/q$.
\end{proposition}

\begin{proof}
Fix a coin sequence $h$. By Lemma~\ref{df:lem:two}, under $\Pp^h$ and in
cycle $j$, $e=n+(h_j-w_j)\delta_j$ and $x=\beta n+h_j\Delta_j$ with $n$
conditionally $N(0,\gamma)$ given $\FQ_t$, and $w_j$ is driven by
$\bar I^h$ through \eqref{df:eq:ell1} if $h_j=1$ and through
$d\ell_j=-\Delta_j^2/(2\sz^2)dt+\Delta_j\sz^{-1}d\bar I^h$ if $h_j=0$.
The law of the flow in cycle $j$ therefore depends on $h$ only through
$h_j$. In the honest branch $x=\beta n$, $\E^h[xe\mid\FQ_t]=\beta\gamma$
and $\E^h[|x|\mid\FQ_t]=\beta\sqrt{2\gamma/\pi}$, which is (i). In the
decoy branch the harvest flow is
$M\dfone\{t<\theta_j\}(r_j|\delta_j|-\vk)$ and the estimates of the proof
of Theorem~\ref{df:thm:push} apply under $\Pp^h$ without the factor $q$;
this is (ii). The price rule is a functional of $Q$ and does not depend
on how the coins are drawn, so (iii) follows by averaging.
\end{proof}

\paragraph{The coin game.} Suppose now that the market knows that the
coin is the trader's choice. Fix all parameters of the push decoy except
the frequency, with $P$ a multiple of the burst period, so that all
cycles after the first descent are alike. For a belief $\hat q\in(0,1)$ let $\mathfrak p^{\hat q}$
be the price rule of the push decoy with $\hat\lambda=\ln((1-\hat q)/\hat q)$
in \eqref{df:eq:ell} and $M=\sz\sqrt{\hat\lambda^+/(2T_h)}$ (for
$\hat q\ge\tfrac12$ no harvest is prescribed); at the boundary beliefs
$\hat q\in\{0,1\}$ set $w_j\equiv\hat q$ and $M=0$ (no harvest
prescribed). The trader chooses the frequency $q\in[0,1]$ with which
she fakes and follows the profile otherwise. Her payoff is
$J(q;\hat q)=(qG_1(\hat q)+(1-q)G_0)/P$. An \emph{equilibrium of the
coin game} is a $q^*$ with $J(q^*;q^*)\ge J(q;q^*)$ for all $q$: the
belief is correct and the frequency is a best response to it.

\begin{theorem}[the decoy harvest does not survive a rational coin]\label{df:thm:coin}
Let $2\varepsilon^2<4k/\pi$. In every equilibrium $q^*$ of the coin game
the trader's profit is negative: $J(q^*;q^*)\le G_0/P<0$. If
$G_1(\hat q)>G_0$ for a belief $\hat q\in(0,1)$, which holds for every
small $\hat q>0$ under the hypotheses of Theorem~\ref{df:thm:push}, then
$\hat q$ is not an equilibrium: the unique best response to it is to
fake in every cycle.
\end{theorem}

\begin{proof}
$J(\cdot\,;\hat q)$ is affine in $q$. If $0<q^*<1$ then
$G_1(q^*)=G_0$ and $J=G_0/P$. If $q^*=0$ then $J=G_0/P$. If $q^*=1$ the
market is certain of the decoy, $w_j\equiv1$, the price is
$\hat Y+\delta_j$, the error is $n$ in the decoy branch, and no harvest
is prescribed; the flow is $\beta\gamma-\vk\,\E|\beta n+\beta u_j|
\le\beta\gamma-\vk\beta\sqrt{2\gamma/\pi}$, so $G_1(1)\le G_0$. The sign
of $G_0$ is Proposition~\ref{df:prop:fake}(i), and the last statement is
affinity again.
\end{proof}

The mechanism is the indifference condition of a mixed strategy. A rare
decoy is profitable because it is rare. A trader who can choose when to
fake does so more often, the market's prior rises, and the budget
$\lambda$ shrinks until the harvest only pays for the push. What she
earns in equilibrium is what the honest branch earns, and in the
profiles of this section the honest branch only pays for tracking. The
same argument applies to the mirror decoy: its decoy cycles earn the
harvest and its honest cycles do not.

The negative sign in Theorem~\ref{df:thm:coin} is specific to the coin
game, in which the only choice of the trader is the frequency of fake
cycles inside one prescribed family. It is not a statement about the
capacity game with all strategies. There every price rule leaves the
trader a positive payoff, so every equilibrium has a positive surplus
(Theorems~\ref{ef:thm:centred} and~\ref{ef:thm:pos}): at the price rule
of an equilibrium of the coin game the trader has a profitable deviation
outside the family.

\begin{remark}[a benchmark for the hold, and where the rent goes]\label{df:rem:back}
Could a different decoy, in which both branches trade optimally, keep a
sublinear rate in equilibrium? The following computation suggests that it
could not. It is a benchmark, not a theorem about the capacity game.
During the hold the public state is that of a binary insider problem:
the fundamental is $\hat Y$ with probability $1-\pi_0$ and
$\hat Y-E$ with probability $\pi_0$, the trader knows which, and the
price is $\hat Y-wE$. Without capacity cost, with the truth revealed
after a time $T$ and with both types optimising, the formulas of
\citet{back1992} give the expected profits
\[
 J_d=E\sz\sqrt T\;\E(Z-z_0)^+,\qquad J_h=E\sz\sqrt T\;\E(z_0-Z)^+,\qquad z_0=\Phi^{-1}(\pi_0),
\]
for the decoy type and the honest type, $Z$ standard normal, so that
$J_d-J_h=E\sz\sqrt T\,|z_0|$ for $\pi_0\le\tfrac12$. The rare type earns
$E\sz\sqrt{2T\ln(1/\pi_0)}$ to leading order, the budget of
Proposition~\ref{df:prop:frozen}, and the common type earns only from
false alarms. Indifference at the coin requires $J_d-J_h$ to equal the
cost of the push. If the push is cheap, as it is with burst tracking,
indifference forces $\pi_0=\tfrac12$: the decoy becomes a public fair
lottery, its variance is of the order of $E^2$ while it lasts, and
profit and variance are proportional, as for the public harvest regimes
of Theorem~\ref{ca:thm:public}. If the push is expensive, the rent of the
rare type is spent on it, the trader keeps $J_h$, and $J_h$ per unit of
the variance exposure $\pi_0(1-\pi_0)E^2T$ decreases as the decoy becomes
rarer (from $1.60$ at $\pi_0=\tfrac12$ to $0.17$ at $\pi_0=10^{-8}$, in
units of $\sz/(E\sqrt T)$). In this benchmark rarity lowers the profit
per unit of variance once the coin is chosen rationally.
\end{remark}

\subsection{Numerical statements}\label{df:sec:num}

The program distributed with this edition in the directory
\nolinkurl{verification/generators/v390_decoy_floor_ic} computes the
following at the benchmark $\sz=\Sigma=1$,
$a=1/4$, $k=1/10$ ($\vk=0.44721$, $1/\ell_G=0.92655$). The numbers are
floating point quadrature or Monte Carlo and are not interval
certificates. All 40 checks of the program pass.
\begin{enumerate}[label=(\alph*)]
\item \emph{Burst calculus.} For $\varepsilon^2=h_0=10^{-3},\dots,10^{-6}$
the integrals of Lemma~\ref{df:lem:descent} lie within the stated bounds
($\int\psi=0.693522$ down to $0.693148$). With $E=4\vk$ and
$T_b=T_h=T_r=0.3$ the offset satisfies $\delta(T_b)=-E$ and
$\delta(P)=0$ to $10^{-10}$, the speed limit of
Proposition~\ref{df:prop:acct}(a) holds at the end of every burst, and
$\Lambda_b=5.978,5.980,5.980,5.980$ against the bound of the proof
$6.518,6.455,6.449,6.449$ and $\Lambda^*=6.449$.
\item \emph{Exact price.} In a discrete-time version of the push decoy,
which is an exact Bayesian model in its own right, a bank of sixteen
Kalman filters (one for each coin history of four cycles) reproduces the
price $\hat Y+w_j\delta_j$, the conditional means and the coin posterior
of Lemma~\ref{df:lem:two} to $10^{-13}$ along simulated paths.
\item \emph{Closed loop with all costs.} The same model with $q=0.02$,
$E=1.2$, $(T_b,T_h,T_r)=(0.5,0.3,0.1)$ and impulsive tracking bursts,
$150\,000$ paths and eight cycles: $\Pi=0.00676\pm0.00005$,
$V=0.01669$; $\E e^2$ equals the mixture formula
($0.01669$ against $0.01665$), the harvest revenue equals
$w_jr_j\eta\delta_j$ ($0.01305$ against $0.01298$), the price is unbiased
and the coin posterior calibrated. The tracking bursts cost $0.00054$ and
the pushes $3\times10^{-6}$ against a harvest of $0.00731$.
\item \emph{Rate, parameters of Corollary~\ref{df:cor:log}.} In the limit
of exact tracking, where a decoy cycle reduces to a one-dimensional
diffusion of the log-likelihood ratio, the product $\lambda V/\Pi$ equals
$22.5$, $19.6$, $19.7$, $20.1$, $20.3$, $20.4$, $20.5$ at
$q=10^{-2},10^{-4},10^{-8},10^{-16},10^{-32},10^{-64},10^{-128}$. The
profit exceeds the bound \eqref{df:eq:Pi} in every row in which that bound
is positive, the variance is below $qE^2e^{2aT_b}$, and
$\E^1\int r\,d\Lambda\le\lambda+2\ln2$ in every row (in the reduced model
the return-phase variance uses the frozen-weight linear-decay upper bound
$r_j(jP+T_b+T_h)E^2e^{-2aT_h}T_r/3$, exact at $a=0$ and an upper bound
for $a>0$).
\item \emph{Rate, optimised parameters.} With the rule ``sell while
$r_j|\delta_j|\ge\vk(1+m)$'' and $(E,T_b,T_h,M,m)$ optimised numerically
for each $q$, $V/\Pi=1.128$, $0.683$, $0.403$, $0.278$, $0.167$,
$0.120$, $0.0735$, $0.0531$, $0.0249$, $0.0120$ at
$q=10^{-1},10^{-2},10^{-3},10^{-4},10^{-6},10^{-8},10^{-12},10^{-16},10^{-32},10^{-64}$,
and $\lambda V/\Pi$ lies between $3.1$ (at $q=10^{-2}$) and $1.77$ (at $q=10^{-64}$). The slope of
$\ln(V/\Pi)$ against $\ln\lambda$ over the last three rows is $-1.07$.
The mirror decoy of Section~\ref{cl:sec:num}(f) has $V/\Pi=0.775$,
$0.375$, $0.282$, $0.239$, $0.191$, $0.166$, $0.136$ at
$q=10^{-1},\dots,10^{-12}$: it is better down to $q=10^{-4}$ and worse
from $q=10^{-6}$ on. The optimal separation is about $1.55\vk$ and the
optimal cycle length is of order $1/\lambda$ ($T_b=0.0037$ at
$q=10^{-64}$). The optimisation is a local search with a Monte Carlo
objective and the values are upper bounds for the best ratio in the
family. In every row of (d) and (e) the ratio exceeds the lower bound of
Proposition~\ref{df:prop:family} taken with $\bar r_1=1$, by a factor of
at least $35$.
\item \emph{General inequalities.} On the closed loop of (c), with $s$
the start and $t$ the middle of the hold,
$\E(|e_t|-c)^+=0.0157$, $0.0097$, $0.0053$ against the right side of
Proposition~\ref{df:prop:speed}, $0.445$, $0.295$, $0.188$, for
$c=\vk/2,\vk,3\vk/2$. Lemma~\ref{df:lem:coupling} is checked at the
extremal coupling $X=\dfone\{Z>z\}$.
\item \emph{Deviations.} Against the price rule of (c): the honest branch
earns $G_0=-0.00049$ per cycle and the decoy branch $G_1=0.329$; faking
in every cycle earns $\Pi=0.362$, which is $54$ times the prescribed
profit, with a realised variance $0.524$; never faking earns
$-0.00054$. Selling or buying at the rate $X=5$ in the window after
$\theta_j$ leaves every price unchanged and adds $0.0013$ to the profit,
linearly in $X$ ($\theta_j$ is reached in $1.3\%$ of the cycles at these
parameters).
\item \emph{Coin game.} $G_1(\hat q)-G_0$ is positive for every belief
$\hat q<\tfrac12$ when the pushes are cheap ($0.326$, $0.139$, $0.074$,
$0.042$, $0.021$, $0.013$, $0.005$ at
$\hat q=0.02,0.1,0.2,0.3,0.4,0.45,0.49$), so the only candidate
equilibrium has no harvest. With costly bursts (duration $2\times10^{-4}$
instead of $10^{-10}$) it changes sign between $\hat q=0.02$ and
$\hat q=0.1$, and the honest branch earns $-0.69$ per cycle at every
belief.
\item \emph{Benchmark of Remark~\ref{df:rem:back}.}
$J_d/(E\sz\sqrt T)=0.399$, $0.953$, $1.666$, $2.330$, $3.719$, $5.612$ and
$J_h/(E\sz\sqrt T)=0.399$, $0.112$, $0.0209$, $0.0034$,
$2.4\times10^{-5}$, below $10^{-6}$, at
$\pi_0=0.5,0.2,0.05,10^{-2},10^{-4},10^{-8}$.
\end{enumerate}
The discrete-time models in (b), (c), (g) and (h) are exact Bayesian
models in their own right; they are discrete analogues of the
continuous-time statements and do not bound the discretisation error of
the latter. The reduced model in (d) and (e) is the limit
$\varepsilon,h_0\to0$ of the continuous-time profile, in which the build
has the likelihood rate $g^2/(4\ln^22\,\Sigma)$ for a push of speed $g$.

\subsection{What is open now}\label{df:sec:open}

\begin{enumerate}[label=(Q\arabic*)]
\item \emph{The lower bound for all profiles.} Whether
$V\ge cF/\ln(1/F)$ holds for every privately adapted profile with a
Gaussian fundamental. The upper bound is Corollary~\ref{df:cor:log}; the
missing estimate is the second term in Remark~\ref{df:rem:missing}. A
bound for profiles $x_t=\varphi(\nu_t,e_t)$ that depend on the private
state only through the current error would be a natural first case,
since the filtering equation for the law $\nu_t$ of $e_t$ involves the
strategy only through $\E[x_t\mid\FQ_t,e_t]$.
\item \emph{The constant.} The value of
$\liminf_{F\downarrow0}\ln(1/F)\,F^{-1}\inf\{V:\Pi\ge F\}$, for which the
numerical optimum inside the push family gives about $1.8$ at the
benchmark, and whether a combination of a mirror and a push improves it.
\item \emph{Equilibrium.} Whether the capacity game with capacity on
demand has an equilibrium at all when the fundamental is Gaussian, and
what its variance is. If one exists its surplus is positive and bounded
below by an explicit constant (Section~\ref{ef:sec}); existence remains
open. By
Proposition~\ref{df:prop:zero} the price must react to orders in every
state in which the error exceeds $\vk$, and
Theorem~\ref{ca:thm:impact} then gives a linear floor whenever the
impact is bounded below; whether the impact is bounded below in every
equilibrium is not known. Theorem~\ref{df:thm:coin} and
Remark~\ref{df:rem:back} suggest that private randomisation does not
lower the variance of an equilibrium.
\end{enumerate}
\par\endgroup

% ===== module ef: equilibrium under capacity on demand, and rules without private memory (follows module df) =====
\begingroup\sloppy
\providecommand{\E}{}\renewcommand{\E}{\mathbb E}
\providecommand{\Pp}{}\renewcommand{\Pp}{\mathbb P}
\providecommand{\vk}{}\renewcommand{\vk}{\varkappa}
\providecommand{\sz}{}\renewcommand{\sz}{\sigma_z}
\providecommand{\FQ}{}\renewcommand{\FQ}{\mathcal F^{Q}}
\providecommand{\cz}{}\renewcommand{\cz}{c_0}
\providecommand{\efG}{}\renewcommand{\efG}{\mathcal G}
\providecommand{\efone}{}\renewcommand{\efone}{\mathbf 1}
\section[Equilibrium and memoryless rules]{Capacity on demand: what every equilibrium obeys, and what survives without private memory}\label{ef:sec}

\subsection{What is asked and what is proved}

Section~\ref{df:sec} ended with two gaps. No equilibrium of the capacity
game with capacity on demand and a Gaussian fundamental is known, so it
is not known whether the sublinear rates of the decoy profiles have any
counterpart in equilibrium (question (Q3) of Section~\ref{df:sec:open}).
And for prescribed profiles the term that separates the heuristic
accounting from a lower bound is not estimated
(Remark~\ref{df:rem:missing}), not even for rules $x_t=\varphi(e_t)$
that use no private memory (question (O3) in the form of
Remark~\ref{cl:rem:o3}).

The idea of this section is that the trader has deviations whose payoff
does not depend on the price rule at all. If her order flow looks to the
market exactly as the flow it expects, the price she faces has a known
law, and her revenue is the covariance of her orders with the
fundamental. The simplest case is a flow that is a Brownian motion: then
every price rule is orthogonal to her orders. This turns statements
about profiles into statements about equilibria.

The results are these.
\begin{enumerate}[label=(\alph*)]
\item \emph{Mimicry.} A strategy whose public forecast coincides with
that of a given profile produces the same law of order flow, and its
payoff against the price rule of the profile is its covariance with the
fundamental minus its rent minus a constant
(Theorem~\ref{ef:thm:mimic}). Against any price rule that is square
integrable on Brownian paths, a centred strategy earns exactly the
surplus it would earn as a profile (Theorem~\ref{ef:thm:centred}).
\item \emph{Every equilibrium is profitable.} In every equilibrium with
such a price rule the surplus is at least the supremum
$\mathfrak F_{\rm cen}$ of the surplus over centred profiles, hence at
least $F_c(2k/\pi)>0$; a centred equilibrium earns exactly
$\mathfrak F_{\rm cen}$ and is a maximiser of the centred profile
problem (Theorem~\ref{ef:thm:centred}). Without any integrability, every
price rule leaves the trader an explicit positive payoff
(Theorem~\ref{ef:thm:pos}). The negative equilibrium profit of the coin
game (Theorem~\ref{df:thm:coin}) is therefore specific to that
restricted game, in which the trader chooses only the probability of a
harvest cycle inside one family of strategies; it is not a property of
the capacity game (see the scope note after that theorem).
\item \emph{The equilibrium floor is reduced to a profile statement.}
Since the surplus of an equilibrium is bounded below by a constant, a
linear floor $V\ge\underline\kappa_{\rm eq}\Pi$ holds in every
equilibrium as soon as profiles with surplus at least $F_c(2k/\pi)$
have a variance bounded away from zero
(Corollary~\ref{ef:cor:reduce}). This is weaker than any rate. It is
proved here under bounds on two public co-movement ratios, which replace
the pathwise bounds on the impact in Theorem~\ref{ca:thm:impact}
(Theorem~\ref{ef:thm:comove}). It is not proved without them.
\item \emph{The within-block term.} The error has a mean-square modulus
of continuity that no strategy can exceed
(Proposition~\ref{ef:prop:modulus}), and with it the within-block term
of Remark~\ref{df:rem:missing} is bounded by the root mean square of the
surprise order (Theorem~\ref{ef:thm:energy}). A second inequality bounds
the variance from below by the mean-square public rent rate
(Proposition~\ref{ef:prop:rent}). Both give floors for bounded order
rates and neither is uniform over all profiles.
\item \emph{Memoryless rules.} For $x_t=\varphi(e_t)$ the stationary law
of the error obeys an exact flux identity in which the impact enters
through its conditional moments given the error
(Proposition~\ref{ef:prop:flux}), and the floors of (c) hold with the
ratio of the largest conditional mean impact to the mean impact
(Corollary~\ref{ef:cor:memoryless}). In the lattice filter the impact of
a memoryless rule is nearly constant in every tested rule that earns a
positive surplus, and the pairs $(V,\Pi)$ follow a closed curve
(Definition~\ref{ef:def:closure}, Numerical result~\ref{ef:num:filter}).
The evidence is that a positive floor and a linear floor both survive
without private memory. A proof would require a bound on the dispersion
of the impact, which is not available.
\end{enumerate}

\subsection{Setting}\label{ef:sec:setting}

The notation is that of Section~\ref{df:sec}:
$d\mu=-a\mu\,dt+\sqrt\Sigma\,dW$ with $a>0$ and stationary initial law
$N(0,V_0)$, $V_0=\Sigma/(2a)$, order flow $dQ=x\,dt+\sz\,dB$, rent
$\vk|x|$ with $\vk=\sqrt{2k}$, $\cz=\sz\sqrt\Sigma$,
$c(V)=\sz\sqrt{\Sigma-2aV}$, and the standing regime $2k<V_0$. A
\emph{strategy} is a filtered probability space $(\Omega,\efG,\Pp)$ that
carries $\mu$, independent $\efG$-Brownian motions $W$ and $B$ and a
$\efG$-progressive order rate $x$ with $\E\int_0^Hx_t^2\,dt<\infty$ for
every $H$. Private randomisation is part of $\efG$. A \emph{price rule}
is a progressively measurable functional $\mathfrak p$ on the space of
continuous paths, and the payoff $J(x;\mathfrak p)$ is that of
Section~\ref{df:sec}, with value $-\infty$ if the expectation is not
defined. The formulation by laws is needed because a feedback rule
against an arbitrary price rule need not have a strong solution
\citep{benes1971}.

A \emph{profile} is a strategy together with its Bayesian price rule,
$\mathfrak p_t(Q)=\E[\mu_t\mid\FQ_t]$. Its \emph{forecast functional} is
a progressively measurable functional $\hat x$ with
$\hat x_t(Q)=\E[x_t\mid\FQ_t]$ for almost every $t$, almost surely. A
profile is \emph{centred} if $\hat x=0$, and then $Q/\sz$ is a Brownian
motion \citep{fujisakikallianpurkunita1972}. For a profile write
$e=\mu-\mathfrak p(Q)$, $c=\E[xe\mid\FQ]$, $\lambda=c/\sz^2$,
$R=\E[|x|\mid\FQ]$, and, when the profile is stationary,
$V=\E e_t^2$ and $\Pi=\E[x_te_t-\vk|x_t|]$. For a stationary profile the
innovations identity $\sz^2\E\lambda^2=\Sigma-2aV$ of \eqref{ca:eq:de}
holds, and $dp=-ap\,dt+\sz\lambda\,dI$ with the innovation $I$. A profile
is an \emph{equilibrium} if $J(x;\mathfrak p)\ge J(x';\mathfrak p)$ for
every strategy $x'$.

A price rule is \emph{square integrable on Brownian paths} if
$\int_0^H\E\,\mathfrak p_t(\sz\beta)^2\,dt<\infty$ for every $H$, where
$\beta$ is a Brownian motion. The Bayesian price rule of a centred
profile has this property, because its flow is $\sz\beta$ and the price
is a conditional mean of $\mu_t$.

\subsection{Mimicry}

\begin{lemma}[the forecast functional determines the law of the flow]\label{ef:lem:law}
Let $x$ and $x'$ be two strategies, possibly on different probability
spaces, with flows $Q$ and $Q'$, and let $\hat x$ be a progressively
measurable functional with $\E[x_t\mid\FQ_t]=\hat x_t(Q)$ and
$\E[x'_t\mid\mathcal F^{Q'}_t]=\hat x_t(Q')$ for almost every $t$, almost
surely. Then $Q$ and $Q'$ have the same law on $C[0,H]$ for every $H$.
\end{lemma}

\begin{proof}
The innovation $I'_t=\sz^{-1}(Q'_t-\int_0^t\hat x_s(Q')\,ds)$ is an
$\mathcal F^{Q'}$-Brownian motion
\citep{fujisakikallianpurkunita1972}, and
$\E\int_0^H\hat x_s(Q')^2ds\le\E\int_0^Hx'^2_s\,ds<\infty$. For $n\ge1$
let $\tau_n(w)=H\wedge\inf\{t:\int_0^t\hat x_s(w)^2ds\ge n\}$, a stopping
time of the canonical filtration, and
\[
 \Phi_n(w)=\exp\Bigl(\frac1{\sz^2}\int_0^{\tau_n}\hat x_s(w)\,dw_s
 -\frac1{2\sz^2}\int_0^{\tau_n}\hat x_s(w)^2ds\Bigr).
\]
Define $\Pp''$ by
$d\Pp''/d\Pp'=\exp(-\sz^{-1}\int_0^{\tau_n(Q')}\hat x_s(Q')\,dI'_s
-\tfrac1{2\sz^2}\int_0^{\tau_n(Q')}\hat x_s(Q')^2ds)$; the exponent has
bounded quadratic variation, so this is a probability by Novikov's
criterion. By Girsanov's theorem \citep[Section~3.5]{karatzasshreve1991}
the process $Q'/\sz$ stopped at $\tau_n(Q')$ is under $\Pp''$ a stopped
Brownian motion, and $d\Pp'/d\Pp''=\Phi_n(Q')$. Hence the law of $Q'$ on
the stopped $\sigma$-field $\mathcal F_{\tau_n}$ of $C[0,H]$ is
$\Phi_n\cdot\mathbb W$, where $\mathbb W$ is the law of $\sz\beta$. The
same holds for $Q$. For $A\in\mathcal F_H$ the set $A\cap\{\tau_n=H\}$
belongs to $\mathcal F_{\tau_n}$, and $\tau_n=H$ for all large $n$ almost
surely under both laws. Therefore
$\Pp'(Q'\in A)=\lim_n\int_{A\cap\{\tau_n=H\}}\Phi_n\,d\mathbb W=\Pp(Q\in A)$.
\end{proof}

A strategy $x'$ \emph{mimics} a profile with forecast functional
$\hat x$ if $\E[x'_t\mid\mathcal F^{Q'}_t]=\hat x_t(Q')$ for almost every
$t$, almost surely. The profile mimics itself. Angle brackets denote the
long-run average $\liminf_{H\to\infty}H^{-1}\int_0^H\cdot\,dt$.
Lemma~\ref{ef:lem:law} is uniqueness in law for a drift that is a
functional of the path. The localised change of measure in its proof is
the classical method of the absolute-continuity theory of processes of
It\^o type \citep{liptsershiryaev2001,benes1971} and is not claimed as
new. The word is used here in a sense unrelated to the mimicking
theorems of \citet{gyongy1986} and \citet{brunickshreve2013}, which
construct a diffusion with the same one-dimensional marginals as a given
It\^o process, or the same law of certain functionals of it: here the
whole law of the order flow is reproduced by a different strategy, and
the statement concerns payoffs.

\begin{theorem}[mimicry principle]\label{ef:thm:mimic}
Let $(x,\mathfrak p)$ be a profile with forecast functional $\hat x$ for
which $\kappa_{\rm pub}=\lim_{H\to\infty}H^{-1}\int_0^H\E[\hat x_t(Q)\,\mathfrak p_t(Q)]\,dt$
exists and is finite, and let $x'$ mimic it. Then
\begin{equation}\label{ef:eq:mimic}
 J(x';\mathfrak p)=\bigl\langle\E[x'_t\mu_t]-\vk\,\E|x'_t|\bigr\rangle-\kappa_{\rm pub}.
\end{equation}
The price rule enters only through the constant $\kappa_{\rm pub}$. If
$(x,\mathfrak p)$ is an equilibrium, then $x$ maximises
$\langle\E[x'_t\mu_t]-\vk\,\E|x'_t|\rangle$ among the strategies that
mimic it.
\end{theorem}

\begin{proof}
By Lemma~\ref{ef:lem:law} the flows $Q'$ and $Q$ have the same law.
Since $\mathfrak p_t(Q')$ is $\mathcal F^{Q'}_t$-measurable and square
integrable (it has the law of $\E[\mu_t\mid\FQ_t]$),
\[
 \E[x'_t\,\mathfrak p_t(Q')]=\E[\hat x_t(Q')\,\mathfrak p_t(Q')]=\E[\hat x_t(Q)\,\mathfrak p_t(Q)] .
\]
Insert this into the definition of $J$. The last statement follows
because \eqref{ef:eq:mimic} holds for $x'=x$ as well.
\end{proof}

\begin{theorem}[centred strategies do not see the price]\label{ef:thm:centred}
Let $\mathfrak F_{\rm cen}$ be the supremum of the surplus
$\langle\E[x_te_t-\vk|x_t|]\rangle$ over centred profiles.
\begin{enumerate}[label=(\roman*)]
\item Let $\mathfrak p$ be any price rule that is square integrable on
Brownian paths, and let $x'$ be a centred profile. Then
$J(x';\mathfrak p)=\langle\E[x'_t\mu_t]-\vk\,\E|x'_t|\rangle$, which is
the surplus of $x'$ under its own Bayesian price. Hence
$\sup_{x'}J(x';\mathfrak p)\ge\mathfrak F_{\rm cen}$.
\item $\mathfrak F_{\rm cen}\ge F_c(2k/\pi)=\cz\bigl(1-V_1(2k/\pi)/V_0\bigr)^{3/2}>0$.
\item Every equilibrium whose price rule is square integrable on
Brownian paths has a surplus $\Pi\ge\mathfrak F_{\rm cen}$, and if it is
stationary, a variance
\[
 V\ \le\ V_0\Bigl(1-\frac{F_c(2k/\pi)^2}{\cz^2}\Bigr).
\]
\item A centred equilibrium has $\Pi=\mathfrak F_{\rm cen}$: it attains
the supremum of the surplus over centred profiles. If that supremum is
not attained, there is no centred equilibrium.
\end{enumerate}
\end{theorem}

\begin{proof}
(i) The flow $Q'$ of a centred profile has the law of $\sz\beta$, so
$\int_0^H\E\,\mathfrak p_t(Q')^2dt<\infty$ and
$\E[x'_t\,\mathfrak p_t(Q')]=\E[\E[x'_t\mid\mathcal F^{Q'}_t]\,\mathfrak p_t(Q')]=0$
for almost every $t$. Under its own Bayesian price $p'$ the same
computation gives $\E[x'_tp'_t]=0$, so the two payoffs coincide.

(ii) For $\beta>0$ let $m$ be the Kalman--Bucy mean of $\mu$ given the
flow of $x=\beta(\mu-m)$, started from its stationary law. This is a
linear system with a strong solution, the conditional law of $\mu_t$ is
$N(m_t,\gamma)$ with $\beta^2\gamma^2=\sz^2(\Sigma-2a\gamma)$, and the
profile is centred with surplus
$\beta\gamma-\vk\beta\sqrt{2\gamma/\pi}=\Phi_{2k/\pi}(\gamma)$. Every
$\gamma\in(0,V_0)$ is obtained, and
$\max_\gamma\Phi_{2k/\pi}(\gamma)=F_c(2k/\pi)$, attained at
$V_1(2k/\pi)<V_0$, which is positive in the standing regime.

(iii) The first claim is (i) and the definition of an equilibrium. The
second is $\Pi\le c(V)$ (Theorem~\ref{la:thm:univ}) with (ii).

(iv) The price rule of a centred equilibrium is square integrable on
Brownian paths, so $\Pi\ge\mathfrak F_{\rm cen}$ by (iii), and
$\Pi\le\mathfrak F_{\rm cen}$ because the equilibrium is a centred
profile.
\end{proof}

Part (i) is the statement of \citet{kyle1985} and \citet{back1992} that
an inconspicuous insider earns the covariance of her terminal position
with the value, here with a rent and for an arbitrary price rule;
inconspicuous trading in discrete time is treated by
\citet{kuhnlorenz2025}. For general pricing rules
\citet{cetindanilova2021} show that the insider's value is infinite
unless jumps and martingale parts of her strategy are penalised, which
restricts the rules that can occur in equilibrium, and
\citet{boulatovbernhardt2015} study the robustness of the static linear
equilibrium of Kyle to other strategies and pricing rules. We are not
aware of a statement that uses the inconspicuous-trade identity to bound
the surplus of every equilibrium from below with a rent, or against an
arbitrary price rule. The search behind this sentence was a targeted one
and is no proof of novelty. Consequence (iii) has no counterpart in the constructions of
Sections~\ref{cl:sec} and~\ref{df:sec}: there the market's price rule is
such that some strategy of the trader earns an unbounded payoff
(Corollary~\ref{df:cor:silent}), and in the coin game the trader is
confined to one family and earns less than nothing
(Theorem~\ref{df:thm:coin}). Once all strategies are allowed, the
trader's surplus in equilibrium is at least what the best centred
profile earns, whatever the market believes.

\begin{corollary}[no constant-impact linear price under a proportional rent]\label{ef:cor:linear}
In the setting of Section~\ref{ef:sec:setting}, that is, with the
proportional rent $\vk|x|$, $\vk>0$, and the stationary mean-reverting
fundamental ($a>0$), no stationary equilibrium has a price rule of the
form $dp=-ap\,dt+\lambda\,dQ$ with a constant $\lambda>0$. In particular
no stationary Gaussian linear profile is an equilibrium of this game.
\end{corollary}

\begin{proof}
Against this rule the error of any strategy solves
\eqref{la:eq:state} with $\eta=a$, and by \eqref{la:eq:br} a strategy
for which $(e,x)$ is stationary earns
$\Gamma^{\rm od}-\E\,s(e_t,x_t)$. By Theorem~\ref{la:thm:br}(b) an
equilibrium requires $\E\,s(e_t,x_t)=0$, that is $|e_t|\le L^*$ and
$x_t=0$ on $\{|e_t|<L^*\}$, because $|u|<\vk$ inside the band. The error
is a continuous semimartingale with bracket $(\Sigma+\lambda^2\sz^2)\,dt$,
so by the occupation times formula
\citep[Section~3.7]{karatzasshreve1991} the set $\{t:|e_t|=L^*\}$ has
Lebesgue measure zero. Hence $x=0$ almost everywhere, the error is an
Ornstein--Uhlenbeck process, and $|e_t|\le L^*$ fails.
\end{proof}

The corollary does not contradict the linear equilibria of the
literature. Linear equilibria exist when the trader pays a quadratic
cost and the value is fixed
\citep{subrahmanyam1998,bargerdonnelly2021,cetin2025}, in one period
with penalties \citep{carrecollindufresnegabriel2022}, and under a hard
terminal constraint on the position \citep{choikwonlarsen2023}. Those
models have a static value, a finite horizon and no proportional rent.
The argument above uses the kink of $\vk|x|$ at zero, which creates the
inaction band of Theorem~\ref{la:thm:br}, and the stationarity of the
error of the Ornstein--Uhlenbeck fundamental; with a smooth convex cost
there is no band and the proof gives nothing.

\subsection{Every price rule leaves a positive payoff}

Theorem~\ref{ef:thm:centred} needs an integrability condition on the
price rule away from the equilibrium path. The following bound needs
none.

\begin{theorem}[positive payoff against every price rule]\label{ef:thm:pos}
For $\theta>\vk$ and $T>0$ let
$\pi_\theta(T)=\Pp(|\xi|>\theta)$ with $\xi\sim N(0,V_0(1-e^{-2aT}))$,
and put
\[
 \Pi_{\min}=\sup_{\theta>\vk,\ T>0}\ \frac{\sz\,(\theta-\vk)\,\pi_\theta(T)^2}{2\sqrt T}>0 .
\]
For every price rule $\mathfrak p$, $\sup_{x'}J(x';\mathfrak p)\ge\Pi_{\min}$.
Every equilibrium has $\Pi\ge\Pi_{\min}$, and every stationary
equilibrium has $V\le V_0(1-\Pi_{\min}^2/\cz^2)$.
\end{theorem}

\begin{proof}
Fix $\theta$, $T$ and $\varepsilon>0$, and let
$\psi(e)=\operatorname{sign}(e)\efone\{|e|>\theta\}$. On a space that
carries $\mu$ and an independent Brownian motion $\beta$, put
$Z=\sz\beta$ and $b_t=\varepsilon\,\psi(\mu_t-\mathfrak p_t(Z))$, which is
bounded and progressive. Under the measure with density
$\exp(\sz^{-1}\int b\,d\beta-\tfrac1{2\sz^2}\int b^2dt)$ on each horizon,
$B=\beta-\sz^{-1}\int b\,dt$ and $W$ are independent Brownian motions and
the law of $\mu_0$ is unchanged. The densities on $[0,H]$ are consistent
in $H$, so on the canonical path space of $(\mu_0,W,\beta)$ they define
one probability on $[0,\infty)$ by Kolmogorov's extension theorem
\citep[Section~3.5]{karatzasshreve1991}. This defines a strategy
$x'_t=\varepsilon\,\psi(e'_t)$ with flow $Q'=Z$ and
$e'=\mu-\mathfrak p(Q')$. Its payoff flow is
$\varepsilon(|e'_t|-\vk)\efone\{|e'_t|>\theta\}\ge\varepsilon(\theta-\vk)\efone\{|e'_t|>\theta\}$.
It is nonnegative because $\theta>\vk$, so its expectation is defined in
$[0,\infty]$ without any integrability of the price rule.

Fix $t\ge T$ and let $\Pp^0$ have density
$\exp(-\sz^{-1}\int_{t-T}^tb\,dB-\tfrac1{2\sz^2}\int_{t-T}^tb^2ds)$ with
respect to the law $\Pp'$ of the strategy. Under $\Pp^0$ the increments
of $Q'$ on $[t-T,t]$ are those of $\sz$ times a Brownian motion that is
independent of the increments of $W$ on that interval and of
$\efG_{t-T}$. Write $\mu_t=e^{-aT}\mu_{t-T}+\xi$, where $\xi$ is a
functional of the increments of $W$ and has the law in the statement.
Then $\xi$ is independent under $\Pp^0$ of
$(\mu_{t-T},\mathcal F^{Q'}_t)$, and
$e'_t=\xi-(\mathfrak p_t(Q')-e^{-aT}\mu_{t-T})$. A centred normal
variable shifted by a constant exceeds $\theta$ in modulus with
probability at least $\pi_\theta(T)$, so
$\Pp^0(|e'_t|>\theta)\ge\pi_\theta(T)$. The relative entropy of $\Pp'$
with respect to $\Pp^0$ is
$\E'\int_{t-T}^tb^2ds/(2\sz^2)\le\varepsilon^2T/(2\sz^2)$, and Pinsker's
inequality gives
$\Pp'(|e'_t|>\theta)\ge\pi_\theta(T)-\varepsilon\sqrt T/(2\sz)$. Hence
\[
 J(x';\mathfrak p)\ \ge\ \varepsilon(\theta-\vk)\Bigl(\pi_\theta(T)-\frac{\varepsilon\sqrt T}{2\sz}\Bigr),
\]
and $\varepsilon=\sz\pi_\theta(T)/\sqrt T$ gives the bound. The
statement on the variance is $\Pi\le c(V)$.
\end{proof}

The proof uses nothing about the price rule except that it is a
functional of the order flow: the fundamental moves by news that no
order flow has yet reflected, and a small order rate cannot inform the
market fast enough to remove the error it trades on.

\subsection{The equilibrium floor as a statement about profiles}

\begin{corollary}[reduction]\label{ef:cor:reduce}
For $F>0$ let $v_*(F)$ be the infimum of $V$ over stationary profiles
with $\Pi\ge F$, and put $F_*=F_c(2k/\pi)$. Every stationary equilibrium
whose price rule is square integrable on Brownian paths satisfies
\[
 V\ \ge\ v_*(F_*)\ \ge\ \frac{v_*(F_*)}{\cz}\,\Pi .
\]
If $v_*(F_*)>0$, the capacity game with capacity on demand has the
linear variance floor $V\ge\underline\kappa_{\rm eq}\Pi$ with
$\underline\kappa_{\rm eq}=v_*(F_*)/\cz$ in every such equilibrium. The
same holds for all stationary equilibria with $F_*$ replaced by
$\Pi_{\min}$.
\end{corollary}

\begin{proof}
By Theorems~\ref{ef:thm:centred}(iii) and~\ref{ef:thm:pos} the
equilibrium is a stationary profile with $\Pi\ge F_*$, respectively
$\Pi\ge\Pi_{\min}$, and $\Pi\le\cz$ by Theorem~\ref{la:thm:univ}.
\end{proof}

The question whether every equilibrium satisfies a linear floor is
thereby separated from the order of the least variance at small profit.
What is needed is only that a surplus bounded away from zero cannot be
earned at a variance tending to zero. Every lower bound of the form
$V\ge\omega(F)$ with $\omega>0$, in particular the conjectured
$V\ge cF/\ln(1/F)$ of question (Q1), gives $v_*(F_*)>0$. No such bound is
proved for all profiles. The next theorem proves it when two public
ratios are bounded.

For a stationary profile with $xe\ge0$ let $g(e)=\operatorname{sign}(e)(|e|-\vk)_+$
and
\[
 G=\E[x\,g(e)\mid\FQ]\ \ge0,\qquad\tilde\pi=\Pp(|e|>\vk\mid\FQ),\qquad\hat g=\E[g(e)\mid\FQ],
\]
and define, whenever the denominators are positive,
\begin{equation}\label{ef:eq:ratios}
 r=\frac{\E[\lambda R]}{\E\lambda\ \E R},\qquad
 \rho_G=\frac{\E[\lambda G]}{\E\lambda\ \E G},\qquad
 r_2=\frac{\E[\lambda^2\tilde\pi]}{\E\lambda^2\ \E\tilde\pi},\qquad
 \eta=\frac{\E[\lambda\hat x\hat g]}{\E[\lambda G]} .
\end{equation}
The ratio $r$ compares the impact in the states in which the trader
rents capacity with the average impact; $\rho_G$ does the same for the
states in which she earns; $r_2$ measures whether the price is more
volatile when a large error is likely. All four are functionals of the
public filter. They equal $1$, $1$, $1$ and $0$ when the impact is
constant and the profile is centred.

\begin{theorem}[floors from co-movement ratios]\label{ef:thm:comove}
Let a stationary profile satisfy $xe\ge0$ and the hypotheses of
Lemma~\ref{ca:lem:tanaka} for the thresholds used below. Let $s=1$ if
the profile is centred and $s=2$ otherwise.
\begin{enumerate}[label=(\alph*)]
\item If $\Pi\ge0$ and $\E R>0$, then
\[
 V\ \ge\ \frac{2k\,(1-V/V_0)}{27\,s^2r^2}.
\]
\item If $\Pi\ge F>0$ and $\eta<1$, then, with $m=\E[xe]=\sz^2\E\lambda$
the revenue,
\[
 V\ \ge\ \frac{4k\,(1-\eta)\,\rho_G\ \E\lambda}{\Sigma+r_2(\Sigma-2aV)}\,F
 \ \ge\ \frac{4k\,(1-\eta)\,\rho_G}{\cz^2\,(1+r_2)}\,m\,F
 \ \ge\ \frac{4k\,(1-\eta)\,\rho_G}{\cz^2\,(1+r_2)}\,F^2 .
\]
\item If $\Pi\ge F>0$, the profile is centred or $\hat g=0$,
$\lambda\ge\underline\lambda>0$ on $\{G>0\}$ and
$\|\lambda\|_{2q}=(\E\lambda^{2q})^{1/(2q)}<\infty$ for some
$q\in(1,\infty]$, then
\[
 V\ \ge\ 2k\,\min\Bigl\{\frac{\underline\lambda F}{\Sigma},\
 \Bigl(\frac{\underline\lambda F}{\sz^2\|\lambda\|_{2q}^2}\Bigr)^{q/(q-1)}\Bigr\}.
\]
\end{enumerate}
\end{theorem}

\begin{proof}
(a) Let $g_0$ be the function of Lemma~\ref{ca:lem:tanaka} at a
threshold $\kappa_0>0$. Since $xe\ge0$,
$xg_0(e)\ge xe-\kappa_0|x|$ and $\lambda\ge0$, so
$\E[\lambda xg_0(e)]\ge\E[\lambda c]-\kappa_0\E[\lambda R]
=\sz^2\E\lambda^2-\kappa_0\E[\lambda R]$. Further
$|\E[g_0(e)\mid\FQ]|\le\kappa_0$ and $|\hat x|\le R$, so
$|\E[\lambda\hat xg_0(e)]|\le(s-1)\kappa_0\E[\lambda R]$. From $\Pi\ge0$,
$\vk\,\E R\le\E[xe]=\sz^2\E\lambda$, hence
$\E[\lambda R]=r\,\E\lambda\,\E R\le r\,\sz^2(\E\lambda)^2/\vk
\le r\,\sz^2\E\lambda^2/\vk$. Insert these into \eqref{ca:eq:tanaka},
drop the drift term and bound the right side by
$\tfrac12\Sigma\,\Pp(|e|>\kappa_0)+\tfrac12\sz^2\E\lambda^2$. With
$\sz^2\E\lambda^2=\Sigma(1-V/V_0)$ this gives
$\Pp(|e|>\kappa_0)\ge(1-V/V_0)(1-2sr\kappa_0/\vk)$. Take
$\kappa_0=\vk/(3sr)$ and use $V\ge\kappa_0^2\Pp(|e|>\kappa_0)$.

(b) At $\kappa_0=\vk$ one has $xg(e)\ge xe-\vk|x|$, so $\E G\ge F$. The
identity \eqref{ca:eq:tanaka} reads
$(1-\eta)\E[\lambda G]+a\E[eg(e)]
=\tfrac12\Sigma\,\E\tilde\pi+\tfrac12\sz^2\E[\lambda^2\tilde\pi]$, hence
$(1-\eta)\rho_G\,\E\lambda\,F\le\tfrac12\E\tilde\pi\,(\Sigma+r_2\sz^2\E\lambda^2)$.
Use $V\ge\vk^2\E\tilde\pi$ for the first bound,
$\sz^2\E\lambda^2\le\Sigma$ for the second, and
$m=\Pi+\vk\,\E R\ge F$ for the third.

(c) Here $\underline\lambda F\le\E[\lambda G]\le\tfrac12\Sigma\,\E\tilde\pi
+\tfrac12\sz^2\E[\lambda^2\tilde\pi]$, and by H\"older's inequality and
$\tilde\pi\le1$,
$\E[\lambda^2\tilde\pi]\le\|\lambda\|_{2q}^2(\E\tilde\pi)^{1-1/q}$. One
of the two terms is at least $\tfrac12\underline\lambda F$.
\end{proof}

Part (c) with $q=\infty$ is Theorem~\ref{ca:thm:impact} with the lower
bound required only where the trader earns. Parts (a) and (b) ask for no
bound on the impact itself. They say where a floor can fail: a profile
whose variance is small against its surplus must rent its capacity in
states of unusually high impact ($r$ large), or earn in states of
unusually low impact ($\rho_G$ small), or move the price most when a
large error is likely ($r_2$ large). The burst and decoy profiles do the
first and the second. Since an equilibrium has $\Pi>0$
(Theorem~\ref{ef:thm:pos}), part (a) applies to every stationary
equilibrium with $xe\ge0$: its variance is at least
$2k(1-V/V_0)/(27s^2r^2)$, a positive floor that depends on the
equilibrium only through $r$.

\begin{remark}[what equilibrium would have to supply]\label{ef:rem:supply}
Proposition~\ref{df:prop:zero} excludes states in which the price does
not react to orders at all while the error exceeds $\vk$. A bound on $r$
or on $\rho_G$ needs more: that the instantaneous impact $\lambda_t$ is
not small where the trader earns. The trader's first-order condition
does not give this. Formally, an additional order at time $t$ moves all
later prices, and the condition for no gain is
$|e_t|-\vk\le\Lambda_t$, where $\Lambda_t$ is the expected effect of the
order on the cost of her own later trades. This involves the derivative
of the whole price functional along her future orders, and
$\lambda_t$ is only its value at the first instant. A state with
$\lambda_t$ close to zero and $|e_t|>\vk$ is therefore compatible with
the first-order condition as long as orders sent in it change the
market's later reading of the flow. Whether this can occur in an
equilibrium is the content of question (Q3) that remains open; what is
proved is that it cannot occur in a centred equilibrium unless the
centred profile problem attains its supremum at such a profile
(Theorem~\ref{ef:thm:centred}(iv)).
\end{remark}

\subsection{The within-block term and two floors for bounded order rates}

\begin{proposition}[mean-square modulus of the error]\label{ef:prop:modulus}
For every stationary profile and $s<t$,
\[
 \E(e_t-e_s)^2\ \le\ 6\,\Sigma\,(t-s)\Bigl(1+\frac{a(t-s)}4\Bigr).
\]
\end{proposition}

\begin{proof}
From $d\mu=-a\mu\,dt+\sqrt\Sigma\,dW$ and $dp=-ap\,dt+\sz\lambda\,dI$,
\[
 e_t-e_s=-a\int_s^te_r\,dr+\sqrt\Sigma\,(W_t-W_s)-\sz\int_s^t\lambda_r\,dI_r .
\]
The three terms have second moments at most $a^2(t-s)^2V$, $\Sigma(t-s)$
and $\sz^2\E\lambda^2(t-s)=(\Sigma-2aV)(t-s)$; the last because
$\lambda$ is $\FQ$-adapted and $I$ is an $\FQ$-Brownian motion. Use
$(u+v+w)^2\le3(u^2+v^2+w^2)$ and $a^2V\le a\Sigma/2$.
\end{proof}

No strategy shakes the price faster than this, bursts included: the
quadratic variation of the price is paid out of the budget
$\sz^2\E\lambda^2=\Sigma-2aV$.

\begin{theorem}[the within-block term, energy form]\label{ef:thm:energy}
Let a stationary profile have $V>0$ and $X_2^2=\E(x_t-\hat x_t)^2<\infty$, and let
$g$ be the odd extension of $e\mapsto(e-\vk/2)^+$, as in
Remark~\ref{df:rem:missing}. For $s<t$ and $T=t-s$,
\begin{equation}\label{ef:eq:within}
 \Bigl|\E\int_s^t\bigl(g(e_r)-g(e_s)\bigr)\,dI_r\Bigr|
 \ \le\ \frac{2}{3\sz}\,\sqrt{6\Sigma\bigl(1+\tfrac{aT}4\bigr)}\ T^{3/2}\,X_2 .
\end{equation}
If moreover $V\le4\vk^2/e$ (with $e$ here the base of the natural
logarithm), then for every $T>0$
\begin{equation}\label{ef:eq:energy}
 \Pi\ \le\ \frac{\sz V}{\vk}\,\sqrt{\frac{2\ln(4\vk^2/V)}{T}}
 +\frac23\sqrt{6\Sigma\bigl(1+\tfrac{aT}4\bigr)T}\ X_2 .
\end{equation}
In particular, with
$A=\sz(V/\vk)\sqrt{2\ln(4\vk^2/V)}$ and $B=\tfrac23\sqrt{6\Sigma}\,X_2$, if
$\Pi\ge0$, $X_2>0$ and $A/B\le4/a$ then
\[
 V\sqrt{2\ln(4\vk^2/V)}\ \ge\ \frac{\vk\,\Pi^2}{10\,\cz\,X_2}.
\]
\end{theorem}

\begin{proof}
Since $dI=dB+\sz^{-1}(x-\hat x)\,dr$ and $g(e_r)-g(e_s)$ is
$\efG$-adapted and square integrable, the left side of
\eqref{ef:eq:within} equals
$\sz^{-1}|\E\int_s^t(g(e_r)-g(e_s))(x_r-\hat x_r)\,dr|$. The function $g$
has Lipschitz constant one, so by the Cauchy--Schwarz inequality and
Proposition~\ref{ef:prop:modulus} this is at most
$\sz^{-1}X_2\int_0^T(6\Sigma r(1+ar/4))^{1/2}dr$, which is bounded by the
right side.

For \eqref{ef:eq:energy} recall from Remark~\ref{df:rem:missing} that
$\Pi\le\E[(x_r-\hat x_r)g(e_r)]$ for every $r$. Integrate over $[s,t]$:
\[
 T\,\Pi\ \le\ \sz\,\E\bigl[g(e_s)(I_t-I_s)\bigr]+\sz\,\E\int_s^t\bigl(g(e_r)-g(e_s)\bigr)dI_r .
\]
Apply Proposition~\ref{df:prop:frozen} to $S=g(e_s)^+$ and, with $-I$ in
place of $I$, to $S=g(e_s)^-$. The function
$(m,v)\mapsto m\sqrt{2\ln(v/m^2)}$ increases in $v$ and, for
$m\le\sqrt{v/e}$, in $m$. Both parts have $\E S^2\le V$ and
$\E S\le\E(|e|-\vk/2)^+\le V/(2\vk)$, and $V/(2\vk)\le\sqrt{V/e}$ by the
hypothesis on $V$. Hence the first term is at most
$\sz\sqrt T\,(V/\vk)\sqrt{2\ln(4\vk^2/V)}$. Divide by $T$. For the last
statement the bound reads $AT^{-1/2}+B(1+aT/4)^{1/2}T^{1/2}$. At
$T=A/B\le4/a$ one has $(1+aT/4)^{1/2}\le\sqrt2$, so
$\Pi\le(1+\sqrt2)\sqrt{AB}$ and
$\Pi^2\le(1+\sqrt2)^2\,\tfrac23\sqrt6\ \cz\,(V/\vk)\sqrt{2\ln(4\vk^2/V)}\,X_2$,
and $(1+\sqrt2)^2\,\tfrac23\sqrt6<10$.
\end{proof}

The within-block term is thus controlled by the energy of the surprise
order and by nothing else that depends on the strategy. This is the
tractable half of the missing step. It is not uniform over profiles,
since $X_2$ is unbounded in the burst and decoy profiles, and no bound
by the variance and a power of $\ln(1/V)$ alone is obtained here. For
profiles with $X_2\le\bar X$ it gives a floor of order
$F^2/\sqrt{\ln(1/F)}$.

\begin{proposition}[variance against the public rent rate]\label{ef:prop:rent}
Let a stationary profile satisfy $xe\ge0$ and the hypotheses of
Lemma~\ref{ca:lem:tanaka}, and let $s$ be as in
Theorem~\ref{ef:thm:comove}. Then
\[
 V\cdot\E R^2\ \ge\ \frac{\cz^2\,(1-V/V_0)^2}{27\,s^2}.
\]
In particular $V\ge\cz^2(1-V/V_0)^2/(27s^2\bar M^2)$ for every such
profile with $|x|\le\bar M$, whatever its surplus.
\end{proposition}

\begin{proof}
As in the proof of Theorem~\ref{ef:thm:comove}(a),
$\tfrac12\sz^2\E\lambda^2-s\kappa_0\E[\lambda R]\le\tfrac12\Sigma\,\Pp(|e|>\kappa_0)$.
By the Cauchy--Schwarz inequality
$\E[\lambda R]\le(\E\lambda^2)^{1/2}(\E R^2)^{1/2}$. With
$u=1-V/V_0$ and $\rho_2=(\E R^2)^{1/2}$ this gives
$\Pp(|e|>\kappa_0)\ge u-2s\kappa_0\sqrt u\,\rho_2/\cz$. Take
$\kappa_0=\cz\sqrt u/(3s\rho_2)$ and use
$V\ge\kappa_0^2\,\Pp(|e|>\kappa_0)$.
\end{proof}

For the Gaussian linear profile the left side is $2\cz^2(1-V/V_0)/\pi$.
A small variance therefore requires a large mean-square rent rate, with
or without profit: tracking the fundamental closely means renting
capacity at a rate whose square is of order $\cz^2/V$.

\subsection{Rules without private memory}

A profile is \emph{memoryless} if $x_t=\varphi(e_t)$ for a measurable
odd function $\varphi$. Its public state is the posterior law of the
error (Proposition~\ref{la:prop:ks}), and the impact
$\lambda_t=\sz^{-2}\int e\varphi\,\rho_t$ is a functional of it. For a
stationary profile whose error has a density $\nu$ put
\[
 \Lambda_1(e)=\E[\lambda_t\mid e_t=e],\qquad\Lambda_2(e)=\E[\lambda_t^2\mid e_t=e],\qquad
 \Xi(e)=\E[\lambda_t\hat x_t\mid e_t=e],
\]
and $D(e)=\Sigma+\sz^2\Lambda_2(e)$.

\begin{proposition}[flux identity]\label{ef:prop:flux}
Let a stationary profile have an error with density $\nu$, and assume
the hypotheses of Lemma~\ref{ca:lem:tanaka} for the functions
$e\mapsto(e-e_0)^+$, $e_0\in\mathbb R$. Then for almost every $e_0$
\begin{equation}\label{ef:eq:flux}
 \E\bigl[\bigl(\lambda_t(x_t-\hat x_t)+a\,e_t\bigr)\efone\{e_t>e_0\}\bigr]=\tfrac12\,D(e_0)\,\nu(e_0).
\end{equation}
For a memoryless profile the left side is
$\int_{e_0}^\infty(\Lambda_1\varphi-\Xi+a\,e)\,\nu\,de$, so that
\[
 \Lambda_1\varphi\,\nu=\Xi\,\nu-a\,e\,\nu-\tfrac12(D\nu)'
\]
in the sense of distributions.
\end{proposition}

\begin{proof}
It\^o's formula for $\tfrac12((e-e_0)^+)^2$ along \eqref{ca:eq:de} and
stationarity give, exactly as in Lemma~\ref{ca:lem:tanaka},
\[
 \E\bigl[\bigl(\lambda(x-\hat x)+ae\bigr)(e-e_0)^+\bigr]=\tfrac12\,\E\bigl[(\Sigma+\sz^2\lambda^2)\efone\{e>e_0\}\bigr]
 =\tfrac12\int_{e_0}^\infty D\,\nu\,de .
\]
The left side is absolutely continuous in $e_0$ with derivative
$-\E[(\lambda(x-\hat x)+ae)\efone\{e>e_0\}]$, by dominated convergence.
Differentiate both sides.
\end{proof}

If the impact were constant and the profile centred, the identity would
be the stationary Fokker--Planck equation of an autonomous diffusion,
and the rent would be $\vk\lambda^{-1}\int|\tfrac12D\nu'+ae\nu|$, the
total-variation form that gives the floor $2k/3$ for the score profiles
(Theorem~\ref{la:thm:env}). The random posterior shape enters only
through the dependence of $\Lambda_1$, $\Lambda_2$ and $\Xi$ on $e$.

\begin{corollary}[memoryless floors]\label{ef:cor:memoryless}
Let a stationary memoryless profile satisfy $e\varphi(e)\ge0$ and the
hypotheses of Theorem~\ref{ef:thm:comove}. Put
\[
 r_\varphi=\frac{\operatorname*{ess\,sup}_e\Lambda_1(e)}{\E\lambda},\qquad
 \underline\rho=\frac{\operatorname*{ess\,inf}_{|e|>\vk}\Lambda_1(e)}{\E\lambda},\qquad
 \bar r_2=\frac{\operatorname*{ess\,sup}_{|e|>\vk}\Lambda_2(e)}{\E\lambda^2}.
\]
If $\Pi\ge0$ and $\varphi\ne0$, then $V\ge2k(1-V/V_0)/(27s^2r_\varphi^2)$.
If $\Pi\ge F>0$ and $\eta<1$, then
\[
 V\ \ge\ \frac{4k\,(1-\eta)\,\underline\rho\ \E\lambda}{\Sigma+\bar r_2(\Sigma-2aV)}\,F .
\]
\end{corollary}

\begin{proof}
For a memoryless profile $|x|$, $xg(e)\ge0$ and $\efone\{|e|>\vk\}$ are
functions of $e$, so
$\E[\lambda R]=\E[\lambda|x|]=\E[\Lambda_1(e)|\varphi(e)|]\le r_\varphi\E\lambda\,\E R$,
$\E[\lambda G]=\E[\Lambda_1(e)\varphi(e)g(e)]\ge\underline\rho\,\E\lambda\,\E G$
and $\E[\lambda^2\tilde\pi]=\E[\Lambda_2(e)\efone\{|e|>\vk\}]\le\bar r_2\,\E\lambda^2\,\E\tilde\pi$.
Hence $r\le r_\varphi$, $\rho_G\ge\underline\rho$ and $r_2\le\bar r_2$
in \eqref{ef:eq:ratios}, and Theorem~\ref{ef:thm:comove} applies.
\end{proof}

When the impact is constant the second bound is
$V\ge4k\lambda F/(\Sigma+\sz^2\lambda^2)$ with
$\sz\lambda=\sqrt{\Sigma-2aV}$, which for small $V$ is
$2kF/\cz$, the constant of Theorem~\ref{ca:thm:public} for public
harvest regimes. A memoryless rule cannot time its orders, and the only
way in which its impact can vary is through the random shape of the
posterior. The lattice filter indicates that this variation is small
wherever the rule earns a surplus
(Numerical result~\ref{ef:num:filter}).

\begin{definition}[constant-impact closure and reflection curve]\label{ef:def:closure}
For the barrier rule $\varphi(e)=M\operatorname{sign}(e)(|e|-L)_+$ the
\emph{closure} is the pair $(V,\Pi)$ computed from the autonomous
diffusion with constant impact $\lambda$:
\[
 \nu(e)\propto\exp\Bigl(-\frac{a\,e^2+\lambda M(|e|-L)_+^2}{D}\Bigr),\qquad D=\Sigma+\sz^2\lambda^2,\qquad
 \sz^2\lambda^2=\Sigma-2aV,
\]
with $V=\int e^2\nu$ and $\Pi=\int(e\varphi-\vk|\varphi|)\nu$. The
\emph{reflection curve} is its limit $M\to\infty$:
$\nu_L\propto e^{-ae^2/D}$ on $[-L,L]$, $V_L=\int e^2\nu_L$ with the same
two relations, and
$\Pi_L=D(L-\vk)/(2\lambda\,\mathcal E(L))$ with
$\mathcal E(L)=e^{aL^2/D}\int_0^Le^{-as^2/D}ds$.
\end{definition}

\begin{proposition}[properties of the reflection curve]\label{ef:prop:reflect}
For every $L>0$ the equation for $V_L$ has exactly one solution in
$(0,\min\{L^2/3,V_0\})$. The pair $(V_L,\lambda_L)$ satisfies the
innovations identity, and $\Pi_L$ is the payoff of reflection at $\pm L$
against the linear price rule with impact $\lambda_L$
(Theorem~\ref{la:thm:br}). At $a=0$ the curve is the score envelope:
$V_L=L^2/3$ and $\Pi_L=\cz(1-\vk/\sqrt{3V_L})=\Phi_{k/3}(V_L)$. For
$a>0$ the variance at zero surplus is strictly below the score floor,
$V_\vk<2k/3$.
\end{proposition}

\begin{proof}
For fixed $L$ the variance of the density proportional to $e^{-ae^2/D}$
on $[-L,L]$ increases in $D$ and is below $L^2/3$, the variance of the
uniform density, strictly for $a>0$. Since $D=2\Sigma-2aV$ decreases in
$V$, the map $V\mapsto\int e^2\nu_L$ is nonincreasing and has one fixed
point. It lies below $L^2/3$, and below $V_0$ because at $V=V_0$ the
density is that of $N(0,V_0)$ truncated to $[-L,L]$, whose variance is
smaller than $V_0$. The second statement is the last sentence of
Theorem~\ref{la:thm:br} with $\eta=a$, and the identity
$\sz^2\lambda^2=\Sigma-2aV$ is imposed. At $a=0$, $D=2\Sigma$,
$\lambda=\sqrt\Sigma/\sz$ and $\mathcal E(L)=L$.
\end{proof}

The closure is not a profile: with a constant impact and a centred flow
the posterior shape would be deterministic, and for $a>0$ a stationary
deterministic shape is Gaussian. It is a one-parameter approximation
whose error is measured below.

\subsection{Numerical statements}\label{ef:sec:num}

All computations use the benchmark $\sz=\Sigma=1$, $a=\frac14$,
$k=\frac1{10}$ ($\vk=0.4472$, $\cz=1$, $V_0=2$, $2k/3=0.0667$,
$F_c(2k/\pi)=0.4656$, $F_c(k/3)=0.5585$). They are evidence for the
discrete models described and carry no error bounds for the
continuous-time statements.

\begin{numresult}[deviations that do not see the price]\label{ef:num:mimic}
(a) \emph{Centred deviations.} A Gaussian linear strategy
$x'=\beta_1(\mu-m')$ with its own Kalman--Bucy mean $m'$ is simulated
($3000$ paths, step $2\times10^{-3}$, horizon $60$ after a burn-in of
$15$) against three price rules driven by its flow: the linear rule of
the Gaussian profile with gain $\beta_0$, the same rule with the impact
multiplied by $1+0.8\sin(2\pi t/3)$, and a nonlinear rule
$2\tanh(S/2)+0.3S$ of a filtered flow $S$. For
$(\beta_0,\beta_1)=(0.6,0.6)$, $(0.6,1.5)$, $(0.6,0.973)$ and
$(2.5,0.8)$ the value predicted by Theorem~\ref{ef:thm:centred}(i) is
$0.4410$, $0.4449$, $0.4656$ and $0.4615$, and the twelve simulated
payoffs differ from it by at most $0.0075$ (standard errors $0.002$ to
$0.004$; the largest differences occur at $\beta_0=2.5$, where the price
is most volatile and the time step matters most). The covariance of the
order with each price is zero within $0.004$. The profile with
$\beta_0=0.6$ earns $0.4410$, and the deviation $\beta_1=0.973$ earns
$0.4657$ against its price rule, so it is not an equilibrium. Against
the linear rule of the best Gaussian profile a barrier strategy earns
$0.5706$ (closed form with constant impact, $M=200$), against
$F_c(2k/\pi)=0.4656$.

(b) \emph{Positive payoff.} $\Pi_{\min}=0.02915$, attained at
$\theta=0.897$, $T=2.50$. The strategy of the proof of
Theorem~\ref{ef:thm:pos} with these parameters ($\varepsilon=0.286$) is
simulated against five price rules: the zero rule, linear rules with
impact $1$ and $20$, a bounded nonlinear rule, and a rule that reacts
only to an exponentially weighted flow imbalance. Its payoffs are
$0.196$, $0.246$, $4.46$, $0.507$ and $0.219$, each above the bound, and
the occupation $\Pp(|e'|>\theta)$ lies between $0.53$ and $0.96$ against
the lower bound $0.227$ of the proof.
\end{numresult}

\begin{numresult}[memoryless rules in the exact lattice filter]\label{ef:num:filter}
The model is the discrete-time exact Bayes model of
Numerical result~\ref{tz:num:mesh} with one step $h=\min\{10^{-3},0.02/M_{\rm eff}\}$,
where $M_{\rm eff}$ is a slope scale of the rule, on a lattice of mesh
$0.01$ ($0.005$ for thresholds below $0.2$) on $[-6,6]$, horizons $120$
to $400$ after a burn-in of $30$, and $40$ blocks for standard errors.
For the linear rule it returns $V=0.7811$ and $\Pi=0.4657$ against the
exact $0.7808$ and $0.4655$. The scan has $89$ runs: barrier rules
$M\operatorname{sign}(e)(|e|-L)_+$ with $L\in\{0.05,\dots,0.67\}$ and
$M\in\{10,\dots,320\}$ ($51$ runs), step rules
$M\operatorname{sign}(e)\efone\{|e|>L\}$, quadratic and square-root
barriers, a linear rule plus a barrier at $\vk$, $M\sinh(e/w)$, $Me^3$,
and four rules with a separate tracking zone below the harvest zone. Two
runs (the quadratic barrier with $M=800$) violate the innovations
identity by $0.7$, are unresolved in the time step and are discarded;
the other $87$ satisfy it within $0.017$.
\begin{enumerate}[label=(\alph*)]
\item \emph{The impact is nearly constant.} The coefficient of variation
of $\lambda_t$ is at most $0.262$ over all runs and below $0.10$ in $68$
of them; it grows with the gain and with the threshold. The ratio $r$ of
\eqref{ef:eq:ratios} lies in $[1.000,1.067]$, $\rho_G$ in
$[1.000,1.071]$, $r_2$ in $[1.000,1.065]$ and $\eta$ in
$[-0.006,0.012]$. In bins of the error of width $0.025$ with at least $400$
samples, the least conditional mean impact on $\{|e|>\vk\}$ is at
least $0.975$ of the mean impact in every run, and the largest
conditional mean impact over all bins is at most $1.28$ of it.
\item \emph{Inequalities.} All $72$ runs with $\Pi>0$ satisfy
Theorem~\ref{ef:thm:comove}(a) and (b). Those among them with
$V\le4\vk^2/e=0.2943$, the range in which \eqref{ef:eq:energy} is
stated, satisfy \eqref{ef:eq:energy} with a margin of at least a factor
$8$. All $87$ runs satisfy Proposition~\ref{ef:prop:rent}, taken with
$s=2$, with a margin of at least a factor $37.4$ and, where the path was
stored, Proposition~\ref{ef:prop:modulus}. The check of part~(b) of
Theorem~\ref{ef:thm:comove} inserts the measured surplus for $F$ and the
measured ratios; it is a consistency check of the filter against the
identity \eqref{ca:eq:tanaka}, not an independent test of the theorem. The
flux identity \eqref{ef:eq:flux} holds for the barrier $(L,M)=(0.4,20)$
at seven points $e_0\in\{0.1,\dots,0.7\}$ with relative deviations
between $+0.002$ and $+0.018$ (standard errors $0.011$ to $0.015$; four
paths of length $1500$ at $h=2.5\times10^{-4}$).
\item \emph{The closure.} For the $32$ barrier runs in which the impact
varies by less than $10$ per cent the closure of
Definition~\ref{ef:def:closure} reproduces $V$ within $0.8$ per cent and
$\Pi$ within $0.0041$, over the range $V\in[0.006,0.40]$ and
$\Pi\in[-2.73,0.52]$. In the remaining $19$ runs the error grows with
the dispersion of the impact, to $2.1$ per cent in $V$ and $0.0097$ in
$\Pi$ at a coefficient of variation of $0.26$, and the closure
overstates the surplus there.
\item \emph{Floor.} No run with $\Pi>0$ has a variance below
$V_\vk=0.06622$, the zero-surplus variance of the reflection curve; the
least is $0.06903$ at $(L,M)=(0.35,160)$ with $\Pi=0.0050$. Linear
interpolation in $M$ between the sign changes of the barrier family
gives a zero-surplus variance of $0.0889$, $0.0725$ and $0.0683$ at
$L=0.2$, $0.3$ and $0.35$. The runs with small thresholds and large
gains reach $V=0.006$ at a surplus of $-2.7$: tracking by a memoryless
rule is paid for at the rate of Proposition~\ref{ef:prop:rent}.
\item \emph{Ratio.} The largest $\Pi/V$ over all runs is $2.145$
($0.007$) at $(L,M)=(0.6,320)$; the maximum over the reflection curve is
$2.173$ at $L=0.666$, and the ray constant of the score envelope is
$2.138$.
\item \emph{The threshold ceiling.} The reflection curve has the maximum
$\Pi_L=0.5695$ at $L=1.466$ ($V_L=0.657$), above $F_c(k/3)=0.5585$, and
the closure at $(M,L)=(20,1.15)$ gives $0.5647$. The closure thus has
the sign of the excess reported in Numerical result~\ref{tz:num:mesh}
($0.56006$): with $a>0$ the mean reversion of the error inside the band
lowers the variance at a given barrier below $L^2/3$ and raises the
impact, which the score envelope, exact at $a=0$, does not contain. The
closure overstates the excess, in line with (c), since at these
thresholds the impact is far from constant.
\end{enumerate}
The evidence in (a) to (e) is that for memoryless rules a positive
floor near $V_\vk$ and a linear floor with a constant near $1/2.17$ both
hold at the benchmark. It is not a proof: the dispersion of the impact
is measured, not bounded, and rules outside the tested families may
behave differently.
\end{numresult}

\subsection{What is open now}\label{ef:sec:open}

\begin{enumerate}[label=(R\arabic*)]
\item \emph{Existence.} Whether the capacity game with capacity on
demand has an equilibrium. By Theorem~\ref{ef:thm:centred} a centred
equilibrium exists only if the supremum $\mathfrak F_{\rm cen}$ of the
surplus over centred profiles is attained, and then it is a maximiser.
Neither the value of $\mathfrak F_{\rm cen}$ nor its attainment is
known; the Gaussian value $F_c(2k/\pi)$ is a lower bound and $\cz$ an
upper bound.
\item \emph{The floor in equilibrium.} Whether $v_*(F_c(2k/\pi))>0$ in
Corollary~\ref{ef:cor:reduce}, that is, whether a surplus bounded away
from zero forces a variance bounded away from zero for all privately
adapted profiles. This is implied by any lower bound in question (Q1)
and is weaker than each of them. Alternatively, whether the ratio $r$ of
\eqref{ef:eq:ratios} is bounded in every equilibrium.
\item \emph{Memoryless rules.} Whether the conditional impact
$\Lambda_1$ of a memoryless rule is bounded above by a multiple of its
mean. With Corollary~\ref{ef:cor:memoryless} this would decide question
(O3) in the affirmative. The numerical evidence is that the multiple is
close to one in the range of small variances, and that the least
variance at positive surplus is the value $V_\vk$ of the reflection
curve.
\item \emph{The within-block term without the energy.} A bound of the
left side of \eqref{ef:eq:within} by the variance and a power of
$\ln(1/V)$, uniform in $X_2$.
\end{enumerate}
\par\endgroup

% ===== module fb: threshold rules against F_c(k/3), where the sign of the surplus gap changes (follows module ef) =====
\begingroup\sloppy
\providecommand{\E}{}\renewcommand{\E}{\mathbb E}
\providecommand{\vk}{}\renewcommand{\vk}{\varkappa}
\providecommand{\sz}{}\renewcommand{\sz}{\sigma_z}
\providecommand{\cz}{}\renewcommand{\cz}{c_0}
\section[Where threshold rules cross \texorpdfstring{$F_c(k/3)$}{Fc(k/3)}]{Threshold rules against \texorpdfstring{$F_c(k/3)$}{Fc(k/3)}: where the sign of the surplus gap changes}\label{fb:sec}

Section~\ref{tz:sec:mesh} ended with a sign that is not explained. The
bound $F_c(k/3)$ is proved for profiles whose pricing error has a
deterministic shape (Theorem~\ref{la:thm:gauss}(ii)). Threshold rules
under the exact Bayesian price are outside that class. To second order
in the mean reversion rate $a$ they stay below the bound
(Proposition~\ref{rc:prop:second}, Numerical result~\ref{rc:num:kappa}),
and at $a=\frac14$ they exceed it by $0.00158$
(Numerical result~\ref{tz:num:mesh}). The gap therefore changes sign
in between, and Section~\ref{tz:sec:mesh} left open where. This section
measures the gap between the best threshold rule found and $F_c(k/3)$ as
a function of $a$. In a lattice filter computation at unit volatilities
and $k=\frac1{10}$ the gap is negative for $a\le0.15$, positive for
$a\ge0.17$, and changes sign near $a_*\approx0.15$ to $0.16$. The result
is numerical. No existence, uniqueness or monotonicity statement about
$a_*$ is proved, and the third digit depends on how the time step is
extrapolated.

\subsection{Setting and two elementary facts about the benchmark}\label{fb:sec:setting}

The model is that of Section~\ref{tz:sec}:
$d\mu=-a\mu\,dt+\sqrt\Sigma\,dW$, $dQ=x\,dt+\sz\,dB$ with $a>0$, the
price $p_t=\E[\mu_t\mid\mathcal F^Q_t]$, the error $e=\mu-p$, and the
\emph{threshold rule}
\[
 x_t=\varphi_{M,L}(e_t),\qquad \varphi_{M,L}(e)=M\operatorname{sign}(e)\,(|e|-L)_+ .
\]
With $\vk=\sqrt{2k}$ the surplus of a rule is the long-run average
$\Pi=\lim_{T\to\infty}T^{-1}\int_0^T\E[x_te_t-\vk|x_t|]\,dt$. As in
Section~\ref{la:sec:od}, $V_0=\Sigma/(2a)$, $\cz=\sz\sqrt\Sigma$ and, for
$k'>0$,
\[
 \Phi_{k'}(V)=\sz\sqrt{\Sigma-2aV}\,\Bigl(1-\sqrt{2k'/V}\Bigr),
 \qquad F_c(k')=\max_{2k'\le V\le V_0}\Phi_{k'}(V).
\]

\begin{proposition}[closed form]\label{fb:prop:closed}
If $V_0>2k'$, the maximum is attained only at $V_1=(2k'V_0^2)^{1/3}$ and
$F_c(k')=\cz\bigl(1-(2k'/V_0)^{1/3}\bigr)^{3/2}$.
\end{proposition}

\begin{proof}
For $2k'<V<V_0$,
\[
 \Phi_{k'}'(V)=\frac{\sz}{2\sqrt{\Sigma-2aV}}
 \Bigl(\Sigma\sqrt{2k'}\,V^{-3/2}-2a\Bigr).
\]
The bracket decreases strictly and vanishes exactly at
$V^{3/2}=V_0\sqrt{2k'}$. This point lies in $(2k',V_0)$. There
$\sqrt{2k'/V_1}=V_1/V_0=(2k'/V_0)^{1/3}$, and
$\Sigma-2aV_1=\Sigma(1-V_1/V_0)$.
\end{proof}

This is the formula used since Section~\ref{la:sec:od}; it is restated with
its proof because the next statement depends on where the maximum sits.

\begin{proposition}[the bound as an idealised hard band]\label{fb:prop:band}
For $k'=k/3$ and $L>\vk$,
$\Phi_{k/3}(L^2/3)=\sz\sqrt{\Sigma-2aL^2/3}\,(1-\vk/L)$. Hence
$F_c(k/3)$ is the maximum of the right side over admissible $L$,
attained at $L_c^3=3\vk\Sigma/(2a)$.
\end{proposition}

\begin{proof}
$\sqrt{2(k/3)/(L^2/3)}=\sqrt{2k}/L$. The map $L\mapsto L^2/3$ is
increasing, so the maximiser is $L_c^2=3V_1$, and $V_1^3=2kV_0^2/3$ gives
the formula.
\end{proof}

Proposition~\ref{fb:prop:band} reads $F_c(k/3)$ as the surplus of an
idealised hard band: an error uniform on $[-L,L]$, with variance
$L^2/3$, and no loss from fluctuation of the conditional revenue. A
threshold rule with finite $M$ under the exact price has neither
property. Its variance can lie below $L^2/3$, which raises its surplus,
and its conditional revenue fluctuates, which lowers it. The expansion
of Proposition~\ref{rc:prop:second} with the constant of Numerical
result~\ref{rc:num:kappa} indicates that the second effect dominates for
small $a$. That expansion is formal and is not used below. The
constant-impact closure of Definition~\ref{ef:def:closure} has the first
effect only and gives the sign of the excess at $a=\frac14$
(Numerical result~\ref{ef:num:filter}(f)), with an overstated size.

\subsection{Method}\label{fb:sec:method}

Take $\Sigma=\sz=1$ and $k=\frac1{10}$, and define for each $a$
\[
 G_{M,L}(a)=\Pi_{M,L}(a)-F_c(k/3).
\]
The filter is the exact Bayes recursion of the discrete-time model with
step $h$, as in Numerical result~\ref{tz:num:mesh}, on a lattice of mesh
$0.0125$ in a window of half width $8$ that follows the posterior mean.
Steps $h$, $2h$, $4h$ with $h=2.5\times10^{-4}$ share one noise path, and
the extrapolated value is
$\Pi^{\rm ext}=\tfrac13\bigl(8\Pi(h)-6\Pi(2h)+\Pi(4h)\bigr)$, which
removes error terms of order $h$ and $h^2$ if the expansion in $h$
holds. The variance balance (the stationary mean of
$\Sigma-2av_t-c_t^2/\sz^2$ is zero, with $v_t$ the posterior variance
and $c_t$ the conditional revenue) serves as a control variate with a
cross-fitted slope. Standard errors come from $60$ time blocks.

The pair $(M,L)$ was chosen by repeated quadratic fits in
$(\log M,\log L)$ on one screening path of length $1200$ for each
$a\in\{0.03,0.06,0.10,0.15,0.20,0.25\}$. Every value reported below was
then recomputed on fresh random paths: two of length $6000$ at those six
values, and two of length $3000$ at $a\in\{0.13,0.14,0.16,0.17\}$, where
$(M,L)$ is interpolated by a cubic in $\log a$ and not optimised.
Independent runs are pooled with inverse-variance weights. Fresh paths
remove the selection bias of the screening values.

\subsection{Results}\label{fb:sec:results}

\begin{numresult}[the gap on fresh paths]\label{fb:num:gap}
The pooled gaps $G=\Pi_{M,L}-F_c(k/3)$ are as follows. Standard errors
are in the last digit shown, in units of $10^{-5}$; $V$ is the variance
of the error.
\begin{center}\small
\begin{tabular}{@{}rrrrrrr@{}}
\toprule
$a$ & $M$ & $L$ & $F_c(k/3)$ & $10^5G$ at step $h$ & $10^5G$ extrapolated & $V$\\
\midrule
0.03 & 6.73 & 2.309 & 0.77161 & $-191\,(3)$ & $-151\,(5)$ & 2.560\\
0.06 & 9.16 & 1.820 & 0.71554 & $-173\,(3)$ & $-130\,(4)$ & 1.624\\
0.10 & 11.58 & 1.531 & 0.66631 & $-122\,(3)$ & $-77\,(5)$ & 1.163\\
0.13 & 14.79 & 1.419 & 0.63812 & $-92\,(4)$ & $-37\,(7)$ & 0.974\\
0.14 & 15.51 & 1.386 & 0.62978 & $-73\,(4)$ & $-20\,(5)$ & 0.924\\
0.15 & 16.79 & 1.361 & 0.62187 & $-64\,(3)$ & $-12\,(4)$ & 0.882\\
0.16 & 16.82 & 1.328 & 0.61432 & $-53\,(4)$ & $+8\,(6)$ & 0.846\\
0.17 & 17.41 & 1.302 & 0.60712 & $-34\,(5)$ & $+19\,(6)$ & 0.814\\
0.20 & 19.31 & 1.237 & 0.58722 & $+12\,(3)$ & $+71\,(4)$ & 0.729\\
0.25 & 20.27 & 1.144 & 0.55848 & $+106\,(3)$ & $+155\,(4)$ & 0.632\\
\bottomrule
\end{tabular}
\end{center}
The value at $a=0.25$ agrees with the $+0.00158$ of
Numerical result~\ref{tz:num:mesh}, which was obtained at
$(M,L)=(20,1.15)$ on other paths.
\end{numresult}

\begin{numresult}[location of the sign change]\label{fb:num:astar}
A weighted linear fit of the extrapolated gap over
$a\in\{0.13,\dots,0.17\}$ has its zero at
\[
 a_*=0.156\quad(\text{statistical standard error }0.002),
\]
with $\chi^2=1.1$ on $3$ degrees of freedom and slope $0.014$. A
quadratic fit over $a\in[0.10,0.20]$ gives $0.156$ $(0.002)$. The zero
depends on the treatment of the time step:
\begin{center}\small
\begin{tabular}{@{}lll@{}}
\toprule
estimator & points used & zero of the gap\\
\midrule
finest step $h=2.5\times10^{-4}$, not extrapolated & $0.17,\ 0.20$ & $0.192\ (0.002)$\\
finest step $h/2=1.25\times10^{-4}$, not extrapolated & $0.15,\ 0.20$ & $0.171\ (0.002)$\\
extrapolated from $h,2h,4h$ & $0.13$ to $0.17$ & $0.156\ (0.002)$\\
extrapolated from $h/2,h,2h$ & $0.15,\ 0.20$ & $0.152\ (0.003)$\\
\bottomrule
\end{tabular}
\end{center}
Parentheses are statistical standard errors. The values on independent
paths of length $4000$ with all steps halved are
\begin{center}\small
\begin{tabular}{@{}rrr@{}}
\toprule
$a$ & $10^5G$ at step $h/2$ & $10^5G$ extrapolated\\
\midrule
0.03 & $-175\,(5)$ & $-153\,(7)$\\
0.06 & $-145\,(5)$ & $-116\,(6)$\\
0.10 & $-102\,(6)$ & $-81\,(7)$\\
0.15 & $-32\,(4)$ & $-2\,(5)$\\
0.20 & $+43\,(5)$ & $+70\,(6)$\\
0.25 & $+137\,(5)$ & $+170\,(5)$\\
\bottomrule
\end{tabular}
\end{center}
The unextrapolated zeros move down as the step is halved, towards the
extrapolated values. At $a=0.15$ the extrapolated gap on the half-step
path is $-2\,(5)\times10^{-5}$, which does not determine a sign. The
location is therefore read as $a_*\approx0.15$ to $0.16$, and the third
digit is not claimed. Between $a=0.15$ and $a=0.19$ the sign of the gap
depends on whether and how the step is extrapolated: without
extrapolation at step $h$ the gap is still negative at $a=0.17$.
\end{numresult}

\subsection{Checks and limits}\label{fb:sec:limits}

\begin{enumerate}[label=(\alph*)]
\item Widening the window to half width $12$, or halving the mesh,
changes the surplus by less than $2\times10^{-6}$ on a common path
($a=0.03$ and $a=0.25$).
\item Multiplying $M$ by $3$ or $9$ at fixed $L$ lowers the surplus at
each of the six screening values, so the computation gives no support
for approaching a hard barrier.
\item The variance-balance residual is within two standard errors of
zero in $24$ of the $26$ runs that enter the tables. The two exceptions
are at $3.5$ and $2.9$ standard errors.
\item The screening path gave a positive gap $+23\times10^{-5}$ at
$a=0.15$; the fresh paths give $-12\,(4)\times10^{-5}$. Screening values
should not be used to locate the zero.
\item The maximisation is numerical and covers only the two-parameter
family $(M,L)$. A better member would raise the gap and lower $a_*$. The
positive values at $a\ge0.17$ therefore show, at the accuracy of the
discretisation, that threshold rules exceed $F_c(k/3)$. The negative
values show only that the rules found do not.
\item The values of $(M,L)$ at $a\in\{0.13,0.14,0.16,0.17\}$ are
interpolated and not optimised.
\item There is no interval certificate, no error bound for the limits in
the time step and the mesh, no proof that the surplus of the closed loop
is continuous in $a$, and no proof that the gap has only one zero. The
expression \emph{sign change} refers to this gap; no change of the
qualitative dynamics is claimed. The benchmark is one value of $k$ at
unit volatilities; how $a_*$ depends on $k$ was not computed.
\end{enumerate}
The programs and their stored outputs are distributed with this edition
in \nolinkurl{verification/generators/v400_fc_bifurcation}.
\par\endgroup

\chapter{Jump noise and multiple marks}\label{ch:jumps-marks}

This chapter collects two extensions that are logically independent.
The first asks which part of the noise floor of Law II survives a
fundamental with jumps. The second adds a second delayed mark to the
verification problem.

\begingroup\sloppy
\providecommand{\E}{}\renewcommand{\E}{\mathbb E}
\providecommand{\F}{}\renewcommand{\F}{\mathcal F}
\providecommand{\tr}{}\renewcommand{\tr}{\operatorname{tr}}
\section{Jump fundamentals: setting}
Keep the observation channels of Law II (Chapter~\ref{sec:mu}),
$dD=\sqrt\rho\,\mu\,dt+dB$, $dQ=x\,dt+\sigma_z\,dB^z$, and let
\begin{equation}\label{jn:eq:state}
 d\mu_t=-A\mu_t\,dt+\Sigma^{1/2}dW_t+dL_t ,
\end{equation}
where $-A$ is stable and $L$, $L_0=0$, is a c\`adl\`ag process independent of
$(\mu_0,W,B,B^z)$. The initial state has finite second moment and finite
entropy. The flow $x$ is adapted to the filtration generated by
$(\mu_0,W,L,B,B^z)$ and has bounded second moment, as in Law II, and $\F_t$
is the observation history of $(D,Q)$. Put $a=\tr A$, $s=\tr\Sigma^{1/2}$,
$U_t=\inf_{z\in\mathbb R^d}\int|y-z|^2\,\pi_t(dy)$ for the regular
conditional law $\pi_t$ of $\mu_t$ given $\F_t$ (so
$U_t=\E[|\delta_t|^2\mid\F_t]$ with $\delta=\E[\mu\mid\F]-\mu$ whenever
$\E|\mu_t|^2<\infty$),
$V_H=H^{-1}\int_0^H\E U_t\,dt$,
$J_H=\sigma_z^{-2}H^{-1}\int_0^H\E|x_t-\E[x_t\mid\F_t]|^2dt$,
$\kappa=\rho+\bar Q/\sigma_z^2$ and
$w(\kappa,a,s^2)=s^2/(a+\sqrt{a^2+\kappa s^2})$.
(B1), (B2) and the cost hypotheses (Theorem M) are those of Laws I and II.

\section{The part that survives every independent input}
\begin{theorem}[Diffusion floor]\label{jn:thm:genie}
Let $\Sigma\succ0$. Assume the filter regularity of Law II for the model
conditional on the whole path of $L$. Then
\begin{equation}\label{jn:eq:genie}
 s^2\le V_H\Big(2a+\rho V_H+J_H+\tfrac{2(h^+_H-h^+_0)^+}{H}\Big),\qquad
 \sup_Hh^+_H<\infty,
\end{equation}
where $h^+$ is the mean entropy of the posterior that also knows $L$, so
under (B1) and (B2) one has $\liminf_{H\to\infty}V_H\ge w(\kappa,a,s^2)$
with no distributional or moment condition on $L$. If in addition
$\E|\mu_t|^2<\infty$ (automatic when $\E|L_t|^2<\infty$) and the datewise
hypotheses of Theorem~M hold, then
\[
 \liminf_{H\to\infty}V_H\ge\max\Big\{2\liminf_H
 H^{-1}\!\int_0^H\E[C/T^I]\,dt,\;w(\kappa,a,s^2)\Big\}.
\]
\end{theorem}
\begin{proof}
Enlarge the information to $\F^+_t=\F_t\vee\sigma(L)$. Let
$d\bar L=-A\bar L\,dt+dL$, $\bar L_0=0$. Then $\tilde\mu=\mu-\bar L$ is the
Gaussian-driven state of Law II, $W$ remains a Brownian motion for the
enlarged filtration by independence, and subtracting the known drift
$\sqrt\rho\,\bar L\,dt$ from $dD$ returns the record channel for $\tilde\mu$.
The flow remains adapted to the underlying filtration, in which $L$ is now
known at time zero. Hence the finite horizon lemma of Law II
applies to $(\tilde\mu,\F^+)$ and gives
$s^2\le V^+_H(2a+\rho V^+_H+J^+_H+2(h^+_H-h^+_0)/H)$. Since $h^+_H-h^+_0\le(h^+_H-h^+_0)^+$ and
$\F_t\subseteq\F^+_t$, projection gives $V_H^+\le V_H$ and $J^+_H\le J_H$.
This proves \eqref{jn:eq:genie}. The entropy $h^+_t$ is bounded by the Gaussian
maximum at the second moment of $\tilde\mu_t$, which stability bounds. The
flow bound $J_H\le\bar QV_H/\sigma_z^2$ of Law II uses only conditional
projection and (B1), (B2) on $\F$, so it is unchanged. Evaluate at horizons
along which $V_H$ tends to its lower limit. The cost comparison is datewise
and does not involve the law of $\mu$.
\end{proof}
\begin{remark}
The same step ($V\ge V^+$) transfers to \eqref{jn:eq:state} every lower bound
on filtering variance that was proved for the model without $L$ and survives
conditioning on $L$, including the power-law entry and saturation bounds,
where $J^+_H\le J_H$ is used together with the moment ratio of $U$.
Attainment statements do not transfer: they are Gaussian statements.
The argument needs independence. Jumps triggered by the trading history, and
jump announcements entering an extra public channel about $W$, are outside
its scope.
\end{remark}

\section{What Poisson jumps add: entropy power}
Let now $L$ be compound Poisson with rate $\lambda$, jump law $\nu$ and
$\E|J|^2<\infty$, and let $\Sigma\succeq0$. Split
$\lambda\nu=\sum_i\lambda_i\nu_i$ into finitely many components. If $\nu_i$
has a density and finite entropy put
$N_i=e^{2h(\nu_i)/d}/(2\pi e)$, and $N_i=0$ otherwise. Define
\[
 \Phi(v)=d\sum_i\lambda_i\,v\log\Big(1+\frac{dN_i}{v}\Big).
\]
Assume the filter regularity of Law II with forward operator
$\mathcal L^*\pi+\lambda(\nu*\pi-\pi)$, including finiteness of the jump term
in the entropy It\^o formula.
\begin{theorem}[Jump-strengthened floor]\label{jn:thm:epi}
Under (B1), (B2),
\begin{equation}\label{jn:eq:epi}
 s^2+\Phi(V_H)\le V_H\Big(2a+\kappa V_H+\tfrac{2(h_H-h_0)}H\Big),
\end{equation}
and $\liminf_HV_H\ge v_J$, the unique positive root of
$v(2a+\kappa v)-\Phi(v)=s^2$ (when $s^2>0$ or some $\lambda_iN_i>0$).
One has $v_J\ge w(\kappa,a,s^2)$, strictly if some $\lambda_iN_i>0$.
\end{theorem}
\begin{proof}
The observations are continuous, so the jumps enter the filter only through
the forward operator. They add to $\dot h_t$ the term
\[
 \Gamma_t=-\lambda\,\E\!\int(\nu*\pi_t-\pi_t)\log\pi_t
 =\sum_i\lambda_i\,\E\big[h(\nu_i*\pi_t)-h(\pi_t)
   +\mathrm{KL}(\nu_i*\pi_t\,\|\,\pi_t)\big]\ge0,
\]
because adding an independent variable cannot lower entropy. The
de Bruijn balance of Law II becomes
\[
 2\dot h_t=-2a+I_t+2\Gamma_t-\rho\,\E U_t
 -\sigma_z^{-2}\E\big|\E[x_t\mid\mu_t,\F_t]-\E[x_t\mid\F_t]\big|^2,
\]
with $I_t=\E[b_t^\top\Sigma b_t]$, $b_t=\nabla\log\pi_t(\mu_t)$. The score
pairing $\E[\delta b^\top\mid\F]=I_d$ is an integration by parts in space and
does not see the dynamics, so $s^2\le V_H\,H^{-1}\int_0^HI_t\,dt$.
By the Shannon--Stam entropy power inequality \citep{shannon1948,stam1959}, applied to $X\sim\pi_t$
and an independent $J_i\sim\nu_i$, and by
$N(\pi_t)\le(\det\mathrm{Cov}\,\pi_t)^{1/d}\le U_t/d$,
\[
 h(\nu_i*\pi_t)-h(\pi_t)\ge\frac d2\log\Big(1+\frac{dN_i}{U_t}\Big).
\]
The right side is convex in $U_t$, so Jensen over dates and histories gives
$2H^{-1}\int_0^H\Gamma_t\,dt\ge\Phi(V_H)/V_H$. Integrate the balance and
insert the pairing bound and $J_H\le\bar QV_H/\sigma_z^2$ to get
\eqref{jn:eq:epi}. Finite jump variance and stability bound $\E|\mu_t|^2$,
hence $\sup h_t$. Finally $\Phi$ is increasing and concave with
$\Phi(0+)=0$, so $f(v)=v(2a+\kappa v)-\Phi(v)-s^2$ is convex, nonpositive
near zero, negative near zero under the stated condition, and tends to
infinity. It has one positive root and is negative below it.
\end{proof}
\begin{corollary}[Pure jumps]
With $\Sigma=0$ (and the regularity above) a jump component with a density
and finite entropy, so that $\lambda_iN_i>0$, still forces $\liminf V_H>0$: $2a+\kappa v\ge\Phi(v)/v$ fails for small $v$.
\end{corollary}

\begin{remark}[Verified filter regularity]\label{jn:rem:verified}
Section~\ref{sec:filter-regularity} (Theorem~\ref{fr:thm:jump} and
Remarks~\ref{fr:rem:jumps}--\ref{fr:rem:scope}) verifies the
filter-regularity hypothesis above on every finite horizon, for every
compound Poisson jump law with $\E|J|^2<\infty$ and for $\Sigma\succeq0$
(including pure jumps $\Sigma=0$), whenever the initial state law is a
Gaussian convolution $\Gamma_0*N(0,V_0)$ with $V_0\succ0$ and finite
second moment and the order flow is either $\F$-adapted (with the
histories of $(D,Q)$ and $(D,B^z)$ coinciding, for instance $x\equiv0$)
or linear with constant loading $x_t=T(\mu_t-p_t)$ ($p_t$ public, with
the histories of $(D,Q)$ and $(D,Q+T\int p)$ coinciding). Conditioning on the
path of $L$ in Theorem~\ref{jn:thm:genie} likewise yields a Gaussian
filter under such channels (Remark~\ref{fr:rem:scope} notes the
matrix-Riccati extension to $d>1$). In the presence of jumps, filter
regularity remains an assumption for nonlinear strategic order flow,
history-dependent loadings, jumps of infinite activity or infinite
variance, and initial laws without a Gaussian convolution factor when
$\Sigma=0$. Without jumps and for a scalar state,
Appendix~\ref{app:filter_reg} proves it for bounded nonlinear order
flow when $\Sigma>0$ and for history-dependent loadings of the linear
rule when $\Sigma\ge0$.
\end{remark}

\section{Why jump variance is not part of the universal floor}
Take $d=1$, $A=\nu_0>0$, $\Sigma=\sigma^2$, a Gaussian initial state of
positive variance, record
channel $\rho>0$, and no information in the flow ($x\equiv0$, or any
$\F$-adapted $x$ for which $\F_t$ coincides with the history of
$(D,B^z)$, so
$J_H=0$ and $\kappa=\rho$). Let $L$ be compound Poisson with rate $\lambda$
and jump sizes $J\sim N(0,c/\lambda)$, so that the jump variance rate
$\lambda\E J^2=c$ is fixed.
\begin{theorem}[Both extremes are attained]\label{jn:thm:sharp}
\begin{enumerate}
\item[(i)] As $\lambda\to0$, $\liminf_HV_H$ and $\limsup_HV_H$ tend to
$w(\rho,\nu_0,\sigma^2)$, the floor without jumps.
\item[(ii)] As $\lambda\to\infty$, they tend to $w(\rho,\nu_0,\sigma^2+c)$,
the Gaussian value at total variance.
\end{enumerate}
\end{theorem}
\begin{proof}
(i) The lower bound is $V_H\ge V_H^+$, by projection, together with the limit
of $V_H^+$ below. For the upper bound, Duncan's identity \citep{duncan1970}, with and without knowledge of $L$, and the Markov property
$L\to\mu\to D$ give
\[
 \tfrac\rho2 H\,(V_H-V^+_H)=I(L;D_{[0,H]}).
\]
Take $H$ a multiple of $\delta$ (other horizons change the average by
$o(1)$). Cut $[0,H]$ into cells of length $\delta$ and write $L$ as cell counts $C$,
positions within cells $O$ and sizes $S$. Then
\[
 I(L;D)=I(C;D)+I(S;D\mid C)+I(O;D\mid C,S).
\]
First, $I(C;D)\le\mathsf H(C)\le H\lambda\,(1-\log(\lambda\delta)+\lambda\delta/2)$,
from the Poisson entropy and $\log n!\le n(n-1)/2$. Second, since $O$ and $S$
are independent given $C$, $I(S;D\mid C)\le I(S;D\mid C,O)$. Given the times
this is a Gaussian channel whose Gram matrix has diagonal at most
$1/(2\nu_0)$. Adding the diffusion part as known only raises the
information, and Hadamard's inequality gives
$I(S;D\mid C,O)\le\frac{\lambda H}2\log(1+\rho c/(2\nu_0\lambda))$.
Third, let $\bar L^\delta$ move each jump to the left end of its cell and
reveal the diffusion part. Then
$I(O;D\mid C,S)\le\frac\rho2\E\int_0^H|\bar L-\bar L^\delta|^2dt$.
A jump of size $J$ moved by at most $\delta$ changes $\bar L$ by at most
$J^2(\delta+\nu_0\delta^2/2)$ in squared $L^2$ norm, and cross terms have zero
mean. Hence the last term is at most
$\frac\rho2cH(\delta+\nu_0\delta^2/2)$. Altogether, uniformly in $H$,
\[
 V_H-V^+_H\le\frac2\rho\Big[\lambda\big(1-\log(\lambda\delta)+\tfrac{\lambda\delta}2\big)
 +\tfrac\lambda2\log\big(1+\tfrac{\rho c}{2\nu_0\lambda}\big)
 +\tfrac{\rho c}{2}\big(\delta+\tfrac{\nu_0\delta^2}2\big)\Big].
\]
Take $\delta=\lambda$. The bracket tends to zero, and $V_H^+$ tends to
$w(\rho,\nu_0,\sigma^2)$ as $H\to\infty$ (Kalman--Bucy).

(ii) By Theorem~\ref{fr:thm:jump}, the filter-regularity hypothesis of
Theorem~\ref{jn:thm:epi} holds on every finite horizon in this Gaussian
record model. The process $\mu$ has the second order structure of an OU
process with
noise variance $\sigma^2+c$. The best linear filter therefore has limiting
error $w(\rho,\nu_0,\sigma^2+c)$, an upper bound for the optimal one. In
Theorem~\ref{jn:thm:epi}, $\Phi(v)=\lambda v\log(1+c/(\lambda v))\uparrow c$
uniformly on compact subsets of $(0,\infty)$, so $v_J$ tends to the same
value.
\end{proof}
\begin{corollary}
Among independent jump processes of given variance rate $c>0$ the constant
$w(\kappa,a,s^2)$ is the best universal noise floor in the scalar linear
flow benchmark $x=T(\mu-p)$, $p$ public: that flow is an extra record of
loading $T/\sigma_z$, makes (B1) an equality, and replaces $\rho$ by $\kappa$
in Theorem~\ref{jn:thm:sharp}(i). In particular the formula
$w(\kappa,a,(\text{total variance}))$ is false as a lower bound for jump
fundamentals.
\end{corollary}

\section{Discrete time: the Fisher information form}
\begin{proposition}
Let $w_\Delta=G_\Delta+Y_\Delta$ with $\sigma>0$,
$G_\Delta\sim N(0,\sigma^2\Delta)$ and $Y_\Delta$ an independent compound
Poisson increment of rate $\lambda$ and finite jump variance
$\E J^2<\infty$.
Then $J(w_\Delta)^{-1}\ge\sigma^2\Delta$ for all $\Delta$, and
$J(w_\Delta)^{-1}=\sigma^2\Delta\,(1+o(1))$ as $\Delta\to0$.
\end{proposition}
\begin{proof}
Convolution cannot raise Fisher information, so
$J(w_\Delta)\le J(G_\Delta)$. Moreover
$J(w_\Delta)=(\sigma^2\Delta)^{-1}-\E\,\mathrm{Var}(Y_\Delta\mid w_\Delta)
(\sigma^2\Delta)^{-2}$, and it suffices that some estimator of $Y_\Delta$
has squared error $o(\Delta)$. Use $\hat Y=w_\Delta1\{|w_\Delta|>\Delta^{1/3}\}$.
The event $\{|G_\Delta|>\Delta^{1/3}\}$ contributes less than any power of
$\Delta$ beyond the terms below. If $Y_\Delta=0$ there is otherwise no error.
If $Y_\Delta\ne0$, an event of probability $O(\Delta)$, the error is
$G_\Delta^2$ when $|w_\Delta|>\Delta^{1/3}$, and $Y_\Delta^2\le4\Delta^{2/3}$
when $|w_\Delta|\le\Delta^{1/3}$ and $|G_\Delta|\le\Delta^{1/3}$. The total is
$O(\Delta^{5/3})$.
\end{proof}
\noindent Thus the Bayesian information lower recursion of Law II, fed with
$J(w_\Delta)^{-1}$, sees only the diffusion as the step shrinks, although
$\mathrm{Var}(w_\Delta)=(\sigma^2+\lambda\E J^2)\Delta$.
The estimator $\hat Y$ is the threshold jump selector of \citet{mancini2009},
and the conclusion agrees with the result of \citet{aitsahaliajacod2008}
that the Fisher information of discrete samples separates the Brownian
volatility from jumps of finite activity as $\Delta\to0$. The proposition
restates this for the information lower bound of Law~II and is not claimed
as new.

\section{Where Gaussianity gives equality}
Without jumps and with a Gaussian initial state, unit linear response makes
every inequality tight (Kalman--Bucy): the posterior is Gaussian, the score is
proportional to the error, and $V=w$. With jumps of finite rate,
$\Gamma_t>0$ at every date, and equality in the entropy power step would
require a Gaussian posterior and Gaussian jumps of proportional covariance.
The bound $v_J$ meets the truth in the two limits of
Theorem~\ref{jn:thm:sharp}. It is not claimed to be sharp at a fixed finite
rate, and for non-Gaussian jump shapes $N_i<\mathrm{Var}(J_i)/d$, so
$\Phi$ stays below the variance even for small frequent jumps. Also open:
strictness of $\liminf V_H>w$ for lattice jumps at fixed rate, and a
matrix-valued version of $\Phi$.
The entropy power inequality has been used for lower bounds in
discrete-time state estimation and control, where the noise enters once per
step \citep{nairevans2004,kostinahassibi2019}, and the entropy balance of
the filter is known for diffusions without jumps
\citep{mayerwolfzakai1984,mitternewton2005}. A targeted search found no
earlier combination of the two for a compound Poisson fundamental in
continuous time, and none of Theorems~\ref{jn:thm:genie}, \ref{jn:thm:epi}
and~\ref{jn:thm:sharp}; to our knowledge these are new.

\endgroup

\begingroup\sloppy
\providecommand{\E}{}\renewcommand{\E}{\mathbb E}
\providecommand{\KL}{}\renewcommand{\KL}{\operatorname{KL}}
\providecommand{\TV}{}\renewcommand{\TV}{\operatorname{TV}}
\providecommand{\Var}{}\renewcommand{\Var}{\operatorname{Var}}
\providecommand{\Cov}{}\renewcommand{\Cov}{\operatorname{Cov}}
\providecommand{\tr}{}\renewcommand{\tr}{\operatorname{tr}}
\providecommand{\T}{}\renewcommand{\T}{^{\mathsf T}}
\noindent The second half of this chapter extends the terminal-mark results
of Chapter~\ref{sec:timing} (Definitions 5.1--5.5, Lemmas 5.8, 5.12 and
5.13, Theorem 5.14, Corollary 5.15) from one mark to two. Numbers
``5.x'' refer to that chapter; its notation is used throughout.

\section{Two delayed marks: setting}

Let $l:[0,H]\to[0,L]$ be a deterministic gain schedule whose variance $V$
satisfies $\underline v\le V_t\le v<w$ and $V_0=v_0<v$. Fix a time $t_s\ge
t_0(v)=\frac1{2a}\log\frac{w-v_0}{w-v}$ at which the deviation ends: under the
splice $x^s$ of Definition 5.11 the trader uses gain $l_w$ on $[0,t_s]$ and
$l$ afterwards; under $x^0$ the trader uses $l$ throughout. Two marks are taken
with \emph{verification delays} $0<D_1<D_2$ after $t_s$,
\[
 t_i=t_s+D_i,\qquad g=D_2-D_1,\qquad H=t_2+\varrho\quad(\varrho\ge0),
\]
\[
 Y_i=\mu_{t_i}+\sigma_i\zeta_i,\qquad
 R=\begin{pmatrix}\sigma_1^2&\rho\sigma_1\sigma_2\\
 \rho\sigma_1\sigma_2&\sigma_2^2\end{pmatrix},
\]
where $(\zeta_1,\zeta_2)$ is standard bivariate normal with correlation
$\rho\in[-1,1]$, independent of everything else, and $\sigma_1,\sigma_2>0$. The
audit record is $(Q_{[0,H]},Y_1,Y_2)$, with laws $P_s,P_0$. The case
$\varrho=0$ makes the late mark terminal.

Let $\tilde l^{\,x}$ and $W^x$ be the gain and filter variance under
$x\in\{0,s\}$ ($W^0=V$, $W^s=W$ of Lemma 5.12), let $\tilde m^x$ be the
corresponding filter, and for $t\ge t_i$ put
\begin{equation}\label{mm:eq:r}
 r^x_i(t)=\exp\int_{t_i}^t\Bigl(a-\frac{\Sigma}{W^x_u}\Bigr)du .
\end{equation}

\section{The exact divergence}

\begin{theorem}[exact law of the record]\label{mm:thm:exact}
Under $x\in\{0,s\}$, conditionally on $Q_{[0,H]}$ the pair $Y=(Y_1,Y_2)$ is
$N(h_x,\Gamma^x+R)$, where
\[
 h_{x,i}=\tilde m^x_{t_i}+\int_{t_i}^Hr^x_i(t)\,l_t\,dQ_t,\qquad
 \Gamma^x_{ii}=W^x_{t_i}-\sigma^2\int_{t_i}^H(r^x_i)^2l_t^2\,dt,
\]
\[
 \Gamma^x_{12}=W^x_{t_2}\,r^x_1(t_2)-\sigma^2\int_{t_2}^Hr^x_1r^x_2l_t^2\,dt .
\]
Set
\[
 \Delta=\int_0^{t_s}e^{-a(t_s-t)}(l_w-l_t)\,dQ_t,\quad
 u=\begin{pmatrix}1\\e^{-ag}\end{pmatrix},\quad
 \eta_i=\int_{t_i}^H(r^s_i-r^0_i)\,l_t\,dQ_t,
\]
$s^2=\sigma^2\int_0^{t_s}e^{-2a(t_s-t)}(l_w-l_t)^2dt$,
$N=\E_s[\eta\eta\T]$ (a deterministic It\^o isometry integral),
$S_x=\Gamma^x+R$ (positive definite), and $K=u\T S_0^{-1}u$. Then
\begin{equation}\label{mm:eq:KL}
\boxed{\;
\KL(P_s\Vert P_0)=\underbrace{\tfrac12 s^2e^{-2aD_1}K}_{\text{level shift}}
+\underbrace{\tfrac12\tr(S_0^{-1}N)}_{\text{smoothing gain}}
+\underbrace{\tfrac12\bigl[\tr(S_0^{-1}S_s)-2-\log\det(S_0^{-1}S_s)\bigr]}_
{\text{covariance}}\;}
\end{equation}
and all three terms are nonnegative. In particular
$\KL(P_s\Vert P_0)\ge\frac12s^2e^{-2aD_1}K$ for every $D_1$.
\end{theorem}

\begin{proof}
By Lemma 5.8, under either strategy $\tilde m^x_t$ and $W^x_t$ are the filter
and its variance, and $Q/\sigma$ is an $\mathcal F^Q$-Brownian motion. For
$t\ge t_i$ let $C_t=\Cov(\mu_{t_i},\mu_t-\tilde m^x_t\mid\mathcal F^Q_t)$. The
Kalman--Bucy fixed-point smoother \citep{rauchtungstriebel1965,meditch1967} gives
\[
 \dot C_t=-\Bigl(a+\frac{\sigma^2\tilde l_t^2}{W_t}\Bigr)C_t,\quad
 C_{t_i}=W_{t_i},\qquad
 d\,\E[\mu_{t_i}\mid\mathcal F^Q_t]=\frac{C_t\tilde l_t}{W_t}\,dQ_t,
\]
\[
 d\Var(\mu_{t_i}\mid\mathcal F^Q_t)=-\frac{\sigma^2C_t^2\tilde l_t^2}{W_t^2}dt
\]
(superscripts omitted). Since $\dot W=\Sigma-2aW-\sigma^2\tilde l^2$, one has
$\frac d{dt}\log(C/W)=a-\Sigma/W$, so $C_t/W_t=r_i(t)$. On $[t_i,H]$,
$\tilde l=l$ under both strategies. This gives $h_x$ and the diagonal of
$\Gamma^x$; the off-diagonal entry follows from the same formulas started from
$\Cov(\mu_{t_1},\mu_{t_2}\mid\mathcal F^Q_{t_2})=C_{t_2}$. Independence of
$\zeta$ adds $R$. Positive definiteness of $\Gamma^x$ for $g>0$ is shown in
Theorem \ref{mm:thm:uniform}, and $R$ is positive semidefinite.

The laws of $Q_{[0,H]}$ coincide (Lemma 5.12(2)), so
$\KL(P_s\Vert P_0)=\E_s\KL\bigl(N(h_s,S_s)\Vert N(h_0,S_0)\bigr)$. By Lemma
5.12(3), $\tilde m^s_{t_i}-\tilde m^0_{t_i}=\Delta e^{-aD_i}$, hence
$h_s-h_0=\Delta e^{-aD_1}u+\eta$. Under $P_s$, $\Delta$ uses the increments of
$Q$ on $[0,t_s]$ and $\eta$ those on $(t_1,H]$; they are independent and
centred, $\E\Delta^2=s^2$. The Gaussian divergence formula and the vanishing of
the cross term give \eqref{mm:eq:KL}. The last term is
$\frac12\sum(\lambda-1-\log\lambda)\ge0$ over the eigenvalues $\lambda$ of
$S_0^{-1/2}S_sS_0^{-1/2}$.
\end{proof}

\paragraph{Stationary closed form.} For $l\equiv l_v$ and $V\equiv v$ (the
limit of large $t_s$) put $\kappa=\Sigma/v-a$, $\beta=\sigma^2l_v^2=\Sigma-2av$
and $P(x)=v-\beta(1-e^{-2\kappa x})/(2\kappa)$. Then $r^0_i(t)=e^{-\kappa(t-t_i)}$,
\begin{equation}\label{mm:eq:stat}
 \Gamma^0=\begin{pmatrix}P(g+\varrho)&e^{-\kappa g}P(\varrho)\\
 e^{-\kappa g}P(\varrho)&P(\varrho)\end{pmatrix},\qquad
 s^2=\frac{\sigma^2(l_w-l_v)^2}{2a}.
\end{equation}
(For $v_0\ne v$, $s^2$ and $\Gamma^0$ converge to these as $t_s\to\infty$.)

\section{Uniform two-sided bounds and the decay law}

Set $\bar w:=\min\{\Sigma/(2a),\,v+w-\underline v\}\le\Sigma/(2a)$ and define
\[
 \kappa_0=\frac{\Sigma}{\bar w}-a\ge a>0,\quad
 c_r=\frac{\Sigma(w-\underline v)}{2a\underline v^2},\quad
 c^2=\frac{\sigma^2L^2c_r^2}{2\kappa_0},\quad
 c_E=(w-\underline v)+\bar wc_r+\frac{\sigma^2L^2c_r}{\kappa_0},
\]
\[
 \bar\alpha=\frac{\sigma^2L}{\underline v},\quad
 I_*=\frac{\bar\alpha^2}{2a\sigma^2},\quad
 p_*=\Bigl(\frac1{\underline v}+I_*\Bigr)^{-1},\quad
 U_*(g)=\Bigl(\frac1{U(g)}+I_*\Bigr)^{-1},
\]
where $U'=\Sigma-2aU-\bar\alpha^2U^2/\sigma^2$, $U(0)=0$ (with $U_*(0)=0$), and
\[
 \lambda_*=\lambda_{\min}(R)+\frac{p_*U_*(g)}{2\bar w}.
\]
Note $\lambda_*>0$ if $g>0$ (every $\rho\in[-1,1]$) or if $|\rho|<1$.

\begin{theorem}[uniform bounds]\label{mm:thm:uniform}
If $\lambda_*>0$, then with $C_4=c^2/\lambda_*+2c_E^2/\lambda_*^2$ and
$C_2=c/\sqrt{2\lambda_*}+c_E/\lambda_*$,
\begin{align}
 \tfrac12s^2e^{-2aD_1}K\;\le\;\KL(P_s\Vert P_0)&\;\le\;
 \tfrac12s^2e^{-2aD_1}K+C_4e^{-4aD_1},\label{mm:eq:KLb}\\
 \Bigl|\TV(P_s,P_0)-\tfrac2\pi\arctan\bigl(\tfrac12se^{-aD_1}\sqrt K\bigr)
 \Bigr|&\;\le\;C_2e^{-2aD_1}.\label{mm:eq:TVb}
\end{align}
Moreover $s^2\le\sigma^2L^2/(2a)$ and $K\le(1+e^{-2ag})/\lambda_*$. The
constants depend on the marks only through $\lambda_*$, and do not
depend on $D_1$, $t_s$, $\varrho$ or $H$.
\end{theorem}

\begin{proof}
\emph{Lower bound on $\Gamma^x$.} $\det\Gamma=\Var(\mu_{t_1}\mid Q)
\Var(\mu_{t_2}\mid\mu_{t_1},Q)$. Conditionally on $\mathcal F^Q_{t_1}$,
$\mu_{t_1}$ has variance $W_{t_1}\ge\underline v$; further observations carry
information at most $I_*$ about it, since conditioning also on the later
increments of $W^\mu$ only reduces the variance and leaves a linear observation
with coefficient $\alpha e^{-a\tau}$, $\alpha\le\bar\alpha$. Hence
$\Var(\mu_{t_1}\mid Q)\ge p_*$. Similarly, given $\mu_{t_1}$ and
$\mathcal F^Q_{t_2}$, the variance of $\mu_{t_2}$ solves the Riccati equation
from $0$ with coefficient $\alpha\le\bar\alpha$ and so is at least $U(g)$ by
comparison; later observations add information at most $I_*$. So
$\Var(\mu_{t_2}\mid\mu_{t_1},Q)\ge U_*(g)$. Because $W_t<w$ on $[0,t_s]$
and $0\le W_t-V_t\le(w-\underline v)e^{-2a(t-t_s)}$ on $[t_s,H]$ with
$V_t\le v$ (Lemma~5.12(1)--(2)) while $W_t<\Sigma/(2a)$ throughout, one
has $W_t\in[\underline v,\bar w]$ and $V_t\in[\underline v,v]$ on
$[0,H]$. Hence $\tr\Gamma\le2\bar w$,
$\lambda_{\min}(\Gamma)\ge\det\Gamma/\tr\Gamma\ge p_*U_*(g)/(2\bar w)$, and
$\lambda_{\min}(S_x)\ge\lambda_*$.

\emph{Differences.} On $[t_s,H]$, $0\le W_t-V_t\le(w-\underline v)
e^{-2a(t-t_s)}$, $W\in[\underline v,\bar w]$ and $V\in[\underline v,v]$.
In \eqref{mm:eq:r},
$a-\Sigma/W^x\le-\kappa_0$, so $r^x_i(t)\le e^{-\kappa_0(t-t_i)}$, and by the
mean value theorem
\[
 |r^s_i-r^0_i|(t)\le e^{-\kappa_0(t-t_i)}\int_{t_i}^t
 \Sigma\frac{|W_u-V_u|}{\underline v^2}du\le c_re^{-2aD_i}e^{-\kappa_0(t-t_i)} .
\]
Hence $N_{ii}\le c^2e^{-4aD_i}$. Inserting these bounds into the entries of
$\Gamma^s-\Gamma^0=:E$ gives $|E_{ij}|\le c_Ee^{-2aD_1}$, so
$\|E\|_F\le2c_Ee^{-2aD_1}$.

\emph{KL.} $\tr(S_0^{-1}N)\le(N_{11}+N_{22})/\lambda_*
\le2c^2e^{-4aD_1}/\lambda_*$. Since $\lambda-1-\log\lambda\le(\lambda-1)^2/
\lambda$, the covariance term in \eqref{mm:eq:KL} is at most
$\frac12\tr(S_0^{-1}ES_s^{-1}E)\le\|E\|_F^2/(2\lambda_*^2)$. This is
\eqref{mm:eq:KLb}.

\emph{TV.} $\TV(P_s,P_0)=\E\,\TV\bigl(N(h_s,S_s),N(h_0,S_0)\bigr)$. Replace
this inner distance by $\TV\bigl(N(h_0+\Delta e^{-aD_1}u,S_0),N(h_0,S_0)\bigr)$.
By the triangle inequality the error is at most the distance caused by the mean
$\eta$ at covariance $S_s$, plus that caused by changing $S_s$ to $S_0$. Pinsker
bounds the first by $|\eta|/(2\sqrt{\lambda_*})$ and the second by
$\|E\|_F/(2\lambda_*)$; and $\E|\eta|\le(\tr N)^{1/2}\le\sqrt2\,c\,e^{-2aD_1}$.
The remaining term is $\E[2\Phi(|X|/2)-1]$, where $\Phi$ here denotes the
standard normal distribution function and $X=\Delta e^{-aD_1}\sqrt K\sim
N(0,\theta^2)$, $\theta=se^{-aD_1}\sqrt K$. The bound on $K$ is
$K\le|u|^2/\lambda_{\min}(S_0)$ with $|u|^2=1+e^{-2ag}$. With $Z$ an independent standard
normal it equals $\Pr(|Z|\le|X|/2)=\frac2\pi\arctan(\theta/2)$.
\end{proof}

\begin{corollary}[decay law]\label{mm:cor:law}
If $\lambda_*$ and $s^2K$ stay bounded away from $0$ as $D_1\to\infty$, then
\[
 \KL(P_s\Vert P_0)=\tfrac12s^2K\,e^{-2aD_1}\,(1+O(e^{-2aD_1})),\qquad
 \TV(P_s,P_0)=\frac{s\sqrt K}{\pi}e^{-aD_1}\,(1+O(e^{-aD_1})).
\]
The exponents $2a$ and $a$ are exact, and are set by the \emph{earlier} delay
alone. The later mark, the noise levels, the correlation and the gap enter only
through $K=u\T(\Gamma^0+R)^{-1}u$. Pinsker's bound $\sqrt{\KL/2}$ has the right
rate but overstates the constant by the factor $\pi/2$.
\end{corollary}

\section{Necessary mark budget}

Let $\mathcal M^{(2)}_H(v,C,z)$ be the class of Definition 5.5 with
$F_{\mathrm{mark}}=F_{\mathrm{mark}}(Q_{[0,H]},Y_1,Y_2)\in[0,Hz]$, where $v_0$,
$\underline v$, $L$ satisfy Assumption 5.4.

\begin{corollary}[budget scaling]\label{mm:cor:budget}
If a mechanism in this class leaves rent at most $\varepsilon H$, then
\begin{equation}\label{mm:eq:budget}
 z\ge\frac{G(v)-\varepsilon-H^{-1}\bigl[K_0(v)+K_w+(D_2+\varrho)
 (J(w)+C_{\mathrm{loss}})\bigr]}{\TV(P_s,P_0)},
\end{equation}
and $\TV$ may be replaced by either of the upper bounds $\sqrt{\KL/2}$
(with \eqref{mm:eq:KL}) or the bound
$\frac2\pi\allowbreak\arctan(\frac12se^{-aD_1}\allowbreak\sqrt K)+\allowbreak C_2e^{-2aD_1}$. Hence if
$D_1\to\infty$, $(D_2+\varrho)/H\to0$, $\lambda_*$ stays bounded away from
zero, $s\sqrt K$ converges to a positive limit, and $\varepsilon<G(v)$ is
fixed,
\[
 \boxed{\;\liminf\,z\,e^{-aD_1}\ge\frac{\pi\,(G(v)-\varepsilon)}
 {\lim s\sqrt K}\;}
\]
\end{corollary}

\begin{proof}
As in the proof of Theorem 5.14(1): the flow term cancels because the laws of
$Q$ agree, the mark term is at most $Hz\TV(P_s,P_0)$, and by Lemma 5.12(4) and
the coercivity inequality of Theorem 5.9, the splice now running for $H-t_s=D_2+\varrho$ time units,
$\Pi(x^s;l)-\Pi(x^0;l)\ge HG(v)-K_0(v)-K_w-(D_2+\varrho)(J(w)+C_{\mathrm{loss}})$.
Then apply Theorem \ref{mm:thm:uniform}.
\end{proof}

This is a necessary condition only; no sufficient funded sanction is
constructed.

\section{Allocation between early noisy and late accurate verification}

Throughout this section $\Gamma=\Gamma^0$ and the criterion is $K$, which orders
both leading terms of Corollary \ref{mm:cor:law} and the asymptotic budget of
Corollary \ref{mm:cor:budget}. It therefore ranks designs for large $D_1$, against
the single-episode splice; it is not a statement about all deviations. Write
$S=\Gamma+R$ and $b=e^{-ag}$.

\begin{proposition}[value of the second mark and of correlation]\label{mm:prop:rho}
\begin{equation}\label{mm:eq:schur}
 K=\frac1{S_{11}}+\frac{(bS_{11}-S_{12})^2}{S_{11}(S_{11}S_{22}-S_{12}^2)}
 =\frac{b^2}{S_{22}}+\frac{(S_{22}-bS_{12})^2}{S_{22}(S_{11}S_{22}-S_{12}^2)} .
\end{equation}
The late mark adds nothing at leading order when $S_{12}=bS_{11}$, that
is at $\rho^*=(bS_{11}-\Gamma_{12})/(\sigma_1\sigma_2)$, and the early
mark adds nothing when $S_{12}=S_{22}/b$, at
$\rho_{**}=(S_{22}/b-\Gamma_{12})/(\sigma_1\sigma_2)$. As a function of
$\rho\in[-1,1]$, $K$ is quasiconvex (decreasing up to whichever of
$\rho^*,\rho_{**}$ lies in $(-1,1)$, and monotone if neither does), so
its maximum over $\rho\in[-1,1]$ is attained at an endpoint. Even at
$\rho=\pm1$, $K$ stays finite when $g>0$.
\end{proposition}

\begin{proof}
\eqref{mm:eq:schur} is the Schur-complement decomposition of $u\T S^{-1}u$. With
$x=S_{12}$, $x_*=bS_{11}>0$ and $x_{**}=S_{22}/b>0$, one has
$x_*x_{**}=S_{11}S_{22}$ and the derivative of
$(x_*-x)^2/(S_{11}S_{22}-x^2)$ is
$2x_*(x_*-x)(x-x_{**})/(S_{11}S_{22}-x^2)^2$. Since
$\min\{x_*,x_{**}\}\le\sqrt{S_{11}S_{22}}\le\max\{x_*,x_{**}\}$, on
$(-\sqrt{S_{11}S_{22}},\sqrt{S_{11}S_{22}})$ this derivative is
nonpositive below $\min\{x_*,x_{**}\}$ and nonnegative above it, giving
quasiconvexity in $\rho$. Finiteness follows from $\Gamma\succ0$.
\end{proof}

The correlation-free intuition ``perfectly correlated noise can be differenced
away'' fails here: at $\rho=-1$ the combination
$\sigma_2Y_1+\sigma_1Y_2$ is noise free, but it observes
$\sigma_2\mu_{t_1}+\sigma_1\mu_{t_2}$, which the verifier still does not know.

\begin{proposition}[early noisy against late accurate]\label{mm:prop:early}
In the stationary case \eqref{mm:eq:stat}, on the same order-flow record with
$\varrho=0$, the early mark alone has
$K_{\mathrm e}=1/(P(g)+\sigma_1^2)$ and the late mark alone
$K_{\mathrm l}=e^{-2ag}/(v+\sigma_2^2)$. Since $P(g)\le v$, the early mark is at
least as informative whenever
\[
 g\ge\frac1{2a}\log\frac{v+\sigma_1^2}{v+\sigma_2^2};
\]
in particular, if $g\ge\frac1{2a}\log(1+\sigma_1^2/v)$ it beats \emph{every}
late mark, even a noiseless one.
\end{proposition}

\begin{proof}
Take the two one-dimensional Gaussian shifts in Theorem \ref{mm:thm:exact}.
\end{proof}

\begin{theorem}[optimal precision split, independent noise]\label{mm:thm:alloc}
Let $\rho=0$, $\pi_i=\sigma_i^{-2}$, $\Pi=\operatorname{diag}(\pi_1,\pi_2)$, and
maximise $K(\pi)=u\T\Pi(I+\Gamma\Pi)^{-1}u$ subject to
$c_1\pi_1+c_2\pi_2=B$, $\pi\ge0$, where $c_i>0$ is the price of precision for
mark $i$. Then:
\begin{enumerate}
\item $K$ is concave in $\pi$, and $\partial K/\partial\pi_i=y_i^2$ with
 $y=(I+\Gamma\Pi)^{-1}u$. A split is optimal iff $y_i^2/c_i$ equals a common
 value for the marks with $\pi_i>0$ and does not exceed it for the others.
\item With $b_i=B/c_i$: \emph{all on the early mark} iff
 $\bigl|b(1+b_1\Gamma_{11})-b_1\Gamma_{12}\bigr|\le\sqrt{c_2/c_1}$;
 \emph{all on the late mark} iff
 $\bigl|1+b_2\Gamma_{22}-b_2b\,\Gamma_{12}\bigr|\le b\sqrt{c_1/c_2}$;
 otherwise both marks are bought, with $|y_1|/\sqrt{c_1}=|y_2|/\sqrt{c_2}$.
\item As $B\to\infty$, $K\to u\T\Gamma^{-1}u<\infty$. If $z=\Gamma^{-1}u$ has no
 zero entry, the optimal precisions satisfy $\pi_i\sim B|z_i|c_i^{-1/2}/
 \sum_j|z_j|c_j^{1/2}$.
\end{enumerate}
\end{theorem}

\begin{proof}
(1) For $\Pi\succ0$, $(\Gamma+\Pi^{-1})^{-1}$ is the parallel sum of $\Pi$ and
$\Gamma^{-1}$, which is matrix concave in $\Pi$ \citep{andersonduffin1969}; concavity
extends to the boundary by continuity. Differentiating,
$\partial_iK=\bigl(e_i\T\Pi^{-1}(\Gamma+\Pi^{-1})^{-1}u\bigr)^2
=\bigl(e_i\T(I+\Gamma\Pi)^{-1}u\bigr)^2$. The optimality condition is KKT for
a concave maximisation on a simplex. (2) Evaluate $y$ at the two corners:
$\Pi=\operatorname{diag}(b_1,0)$ gives $y_1=1/(1+b_1\Gamma_{11})$,
$y_2=b-\Gamma_{12}b_1y_1$; $\Pi=\operatorname{diag}(0,b_2)$ gives
$y_2=b/(1+b_2\Gamma_{22})$, $y_1=1-\Gamma_{12}b_2y_2$. (3) As $\Pi\to\infty$,
$y=\Pi^{-1}z+O(\|\Pi^{-1}\|^2)$; equalise $y_i^2/c_i$.
\end{proof}

\begin{proposition}[separate bonds]
If the mark charge is additive, $F_1(Q,Y_1)+F_2(Q,Y_2)$ with $0\le F_i\le Hz_i$,
the necessary condition becomes $z_1\TV_1+z_2\TV_2\ge$ (the numerator of
\eqref{mm:eq:budget}), where $\TV_i$ is for the record $(Q,Y_i)$. It is linear, so
the smallest total $z_1+z_2$ permitted by it puts everything on the mark with
the larger $\TV_i$; at leading order, the larger of $1/\sqrt{S_{11}}$ and
$b/\sqrt{S_{22}}$. The necessary condition for a joint charge of the same
total is never the more demanding one, since
$\TV(\text{joint})\ge\max_i\TV_i$.
\end{proposition}

\begin{proof}
Apply the mark bound to each $F_i$ separately and add; data processing gives the
last claim.
\end{proof}

\section{Scope of the two-mark results}

\begin{remark}
(i) The results cover one deviation episode ending at $t_s$, with both marks
after it. A trader who knows two calendar audit dates may withdraw before each
of them and deviate again in between; that repeated-splice problem is not
treated, and the allocation above need not be optimal against it.
(ii) If the trader chooses $t_s$ and only one mark exists, its calendar date is
immaterial (the trader shifts with it); ``early against late'' is a comparison of
delays after a given end of deviation.
(iii) Gains are deterministic, priors and mark noise Gaussian, mark noise
independent of strategies.
(iv) The constants in Theorem \ref{mm:thm:uniform} are explicit but very loose; for
numbers use the exact formula \eqref{mm:eq:KL}.
(v) The single-mark Lemma 5.13 is recovered with a sharper leading constant:
$K=1/(v+\tau^2)$ in the stationary case, in place of $1/\tau^2$.
(vi) Related problems differ in what is hidden. Continuous-time agency and
inspection models \citep{sannikov2008,varasmarinovicskrzypacz2020} have
hidden effort or costly reviews of a state, not a deviation concealed
behind an order flow of unchanged law. \citet{baipasqualettigupta2017}
bound the Kullback--Leibler detectability of stealthy attacks on Kalman
filters under continuous monitoring, not delayed marks taken after the
deviation ends. The smoother and the concavity of the parallel sum used in
the proofs are classical. A targeted search found no prior statement of
Theorems~\ref{mm:thm:exact}, \ref{mm:thm:uniform} and~\ref{mm:thm:alloc} or
of Corollary~\ref{mm:cor:law}.
\end{remark}

\endgroup

\chapter{Identification and observability}\label{ch:identification}

\begingroup\sloppy
\providecommand{\Ex}{}\renewcommand{\Ex}{\mathbb{E}}
\noindent
The laws are stated in primitives that no market reports: research cost,
capacity rent, fundamental variance. This chapter asks which of them are
determined by which observations. The answer has a negative part and a
positive part. Public prices and order flow, however long the record,
determine three numbers of the continuous-time economy and leave every cost
parameter free. A short list of further observations, named below, pins the
remaining parameters down, some exactly and some only within bounds. All
statements concern the population law of the observables inside the stated
model class. Nothing here is an estimator, a sampling theory or a test on
data, and no market is located on the map in this chapter.

\paragraph{Convention.} A quantity is \emph{identified} by a set of
observables if it is a function of their joint law across all parameter
points of the model class. Its \emph{identified set} is the set of values
compatible with that law; it is called \emph{sharp} when every member is
attained by some parameter point with the same law.

\section{Primitives, symbols and observables}\label{id:sec:symbols}

The monograph reuses letters across economies. Table~\ref{id:tab:symbols}
separates them.

\begin{table}[!htbp]
\centering\small
\caption{Primitives and the observation that speaks to each.
``One-lot'' is the batch-auction economy of Law~III; ``stationary'' is the
continuous-time economy of Law~IV and of the joint budget theorem. Status:
P point identified, S set identified, under the conditions of the cited
result.}\label{id:tab:symbols}
\begin{tabular}{@{}>{\raggedright\arraybackslash}p{0.25\linewidth}>{\raggedright\arraybackslash}p{0.47\linewidth}>{\raggedright\arraybackslash}p{0.18\linewidth}@{}}
\toprule
Primitive & Observation required & Status \\
\midrule
\multicolumn{3}{@{}l}{\emph{One-lot economy}}\\
announcement hazard $\nu$ & announcement dates $L$, $\nu=1/\Ex L$ & P \\
prior variance $\Sigma_0$ & price increments across lots & P (Thm.~\ref{id:thm:lot}) \\
noise volatility $\sigma$ & variance of signed auction flow & P (Thm.~\ref{id:thm:lot}) \\
insider count $n$ & price increments and $\nu$ & P (Thm.~\ref{id:thm:lot}) \\
research cost $k$, pure entry & entry behaviour & S (Cor.~\ref{id:cor:kbounds}) \\
research cost $k$, mixed entry & distribution of $n$ across like lots & P, conditional (Prop.~\ref{id:prop:mixed}) \\
entry observability & institutional record; not estimated here & not identified \\
\midrule
\multicolumn{3}{@{}l}{\emph{Stationary economy}}\\
noise volatility $\sigma_z$ & quadratic variation of order flow & P (Prop.~\ref{id:prop:public}) \\
mean reversion $a$ & long price record & P (Prop.~\ref{id:prop:public}) \\
diffusion $\Sigma$ & price record and a value anchor & S without anchor; P with it \\
capacity rent $k$ & informed volume, capacity or rent, and count $N$ & P (Thm.~\ref{id:thm:point}) \\
report error $s$, precision $R$ & the same and a value anchor & P (Thm.~\ref{id:thm:point}) \\
research cost $\chi$ & the same; club optimality & P (Thm.~\ref{id:thm:point}) \\
fixed charge $f$ & the same; free entry & S (Thm.~\ref{id:thm:point}) \\
\bottomrule
\end{tabular}
\end{table}

\paragraph{What is not a primitive of these models.} There is no bid--ask
spread. Prices are conditional expectations, so a quoted spread, inventory
cost or order-processing cost has no counterpart, and mapping one onto any
parameter here would require a further model. The price-impact coefficient
$\lambda$ and the effective half-spread of a batch are implications, treated
in Proposition~\ref{id:prop:spread}.

\section{The one-lot economy}\label{id:sec:lot}

Take Theorem~U of Chapter~\ref{sec:strategic} and its assumptions: Gaussian value, exponential lifetime,
$n\ge1$ identically informed insiders, observable entry and the affine
Markov equilibrium (which is necessarily symmetric linear by
Theorem~\ref{thm:law3-affine}). Auctions are spaced $\Delta$ apart, $\Delta$
known from the trading rules, and $q=e^{-\nu\Delta}$. The econometrician
observes, for many independent lots with common $(\Sigma_0,\sigma,\nu)$,
the announcement date, the price path, and possibly the signed batch flow
$y_t=n\beta_tw_t+u_t$, where $w_t=v-p_{t-1}$. All moments below condition on
the auction taking place, which is independent of $v$.

\begin{theorem}[Exact inversion]\label{id:thm:lot}
For a common insider count $n\ge1$ put $r=r_n^*(q)$. Then:
\begin{enumerate}
\item[(i)] $\operatorname{Var}(p_t-p_{t-1})=(1-r)\Sigma_0r^{t-1}$, so two
auction dates identify $r$ and $\Sigma_0$ from prices alone.
\item[(ii)] With $q$ from announcement dates,
\begin{equation}\label{id:eq:ninv}
 n=\frac{(1-r)\,(1+qr^{3/2})}{r\,(1-qr^{3/2})}.
\end{equation}
\item[(iii)] $\operatorname{Var}y_t=\sigma^2\Delta/r$, which identifies
$\sigma$. The impact $\lambda_t=\operatorname{Cov}(p_t-p_{t-1},y_t)/
\operatorname{Var}y_t$ then satisfies
$\lambda_t^2\sigma^2\Delta=r(1-r)\Sigma_0r^{t-1}$.
\item[(iv)] Hence the error share $f_n=(1-q)/(1-qr)$ and the profit
$\pi_n=\sigma\sqrt{\Sigma_0\Delta}\,\Theta(r,q)/n$ are identified.
\end{enumerate}
\end{theorem}
\begin{proof}
(i) $\Sigma_t=\Sigma_0r^t$ and prices form a martingale with increments
orthogonal to the past, so the variance of the increment is
$\Sigma_{t-1}-\Sigma_t$. (ii) The root equation is
$(n+1)r-1=qr^{3/2}(1+(n-1)r)$. It is linear in $n$:
$nr(1-qr^{3/2})=(1-r)(1+qr^{3/2})$. (iii) From $n\lambda_t\beta_t=1-r$ and
$\sigma^2\Delta\lambda_t^2=r(1-r)\Sigma_{t-1}$ one gets
$(n\beta_t)^2\Sigma_{t-1}=\sigma^2\Delta(1-r)/r$; add the noise variance.
(iv) Insert (i)--(iii) into Theorem~U.
\end{proof}

Two points deserve emphasis. In discrete time the variance of batch flow
exceeds the noise variance by the factor $1/r$; equating the two overstates
$\sigma^2$. And \eqref{id:eq:ninv} is overidentifying: it must return a
positive integer, equal to the registered count where entry is recorded.
A failure rejects the joint hypothesis (affine Markov class, common information,
observable entry, common parameters); it does not say which part fails.

Without announcement dates $q$ is unknown and $n$ is only set identified:
$r$ is compatible with exactly those $n$ for which $1/(n+1)<r<r_n^*(1)$,
with the convention $r_1^*(1)=1$.

\begin{proposition}[Spread and impact add no information]\label{id:prop:spread}
The effective half-spread of a batch,
$h_t=\Ex[\operatorname{sign}(y_t)(p_t-p_{t-1})]$, equals
$\Ex|p_t-p_{t-1}|=\sqrt{2(1-r)\Sigma_{t-1}/\pi}$, and the realised spread
$\Ex[\operatorname{sign}(y_t)(p_t-v)]$ is zero.
\end{proposition}
\begin{proof}
$p_t-p_{t-1}=\lambda_ty_t$ with $\lambda_t>0$, which gives the first equality;
the Gaussian absolute moment and (i) give the second. The last statement is
$\Ex[v-p_t\mid y_t,\text{history}]=0$.
\end{proof}
In this model the effective spread carries the same information as the
variance of price changes, and a nonzero realised spread contradicts the
pricing assumption.

\subsection{Research cost: bounds from entry}

\begin{corollary}[Sharp bounds under pure or sequential entry]\label{id:cor:kbounds}
Let the pool be $N$ and the equilibrium count $n$. The sharp identified set
of the research cost is
\[
 \pi_{n+1}(\Delta)\le k\le\pi_n(\Delta)\quad(1\le n<N),\qquad
 0<k\le\pi_N(\Delta)\quad(n=N),\qquad k\ge\pi_1(\Delta)\quad(n=0).
\]
\end{corollary}
\begin{proof}
Theorem~T(E): these are exactly the values of $k$ for which $n$ is an
equilibrium count (at a boundary, $n$ is one of two). At $n=0$ there is no
trading, so $\pi_1$ must be computed from comparable lots with trading. The trading stage
depends on $n$ and not on $k$, so every such $k$ generates the same law of
prices and flow.
\end{proof}

Bounding a cost by the profit thresholds at which the observed number of
entrants is an equilibrium is the principle of \citet{bresnahanreiss1991};
the corollary applies it to the rents of Theorem~U and is not claimed as new.

\begin{corollary}[Position on the Law~III map]\label{id:cor:z}
With $z=k/G_{\max}$ and $G_{\max}=\sigma\sqrt{\Sigma_0/(2\nu)}$,
\[
 \frac{\pi_n}{G_{\max}}=\frac{\sqrt{2\nu\Delta}\;\Theta(r_n^*(q),q)}{n}
\]
depends on $(n,q)$ only. Hence the point $(\nu\Delta,z)$ is located, up to the
interval in Corollary~\ref{id:cor:kbounds}, by price changes and announcement
dates alone. Order flow and money amounts are needed only to express $k$ in
currency.
\end{corollary}
\begin{proof}
Divide the expression for $\pi_n$ by $G_{\max}$.
\end{proof}

If lots with different known $\Delta_j$ (or $\nu_j$) share the same $k$, the
identified set is the intersection of the intervals
$[\pi_{n_j+1}(\Delta_j),\pi_{n_j}(\Delta_j)]$. An empty intersection rejects
the common cost. A change of trading clock therefore carries identifying
information; its validity rests on the invariance of $k$.

\begin{proposition}[Point identification under symmetric mixing]\label{id:prop:mixed}
Suppose $m\ge2$ potential entrants mix symmetrically and independently, no other player enters,
$p\in(0,1)$, the same $(k,\Delta)$ holds in all lots, and $m$ and $p$ are
unknown. Then $p=1-\operatorname{Var}n/\Ex n$, $m=\Ex n/p$, and
\[
 k=\Ex\big[\pi_{1+\mathrm{Bin}(m-1,p)}(\Delta)\big].
\]
\end{proposition}
\begin{proof}
$n\sim\mathrm{Bin}(m,p)$ gives the two moments; the display is the
indifference condition of Theorem~T(E).
\end{proof}
The identification is conditional on the equilibrium selected. Pure entry
with research costs that differ across lots can produce the same
distribution of $n$, and then $k$ is not one number. The count distribution
alone does not separate the two explanations.

\paragraph{Entry observability.} Theorem~\ref{id:thm:lot} and both
corollaries assume that the market maker knows $n$. The monograph does not
solve the equilibrium with hidden entry, so it supplies no inversion for
that case and no likelihood that would let data decide between the two.
Appendix~\ref{app:hidden_entry} gives bounds on entry and on the price
error under hidden entry, which are inequalities and do not identify $n$.
Whether $n$ is public before the first auction is a fact about the
institution, to be documented. It is not estimated.

\section{The stationary economy: what public data determine}\label{id:sec:public}

Now take the economy of the joint budget theorem (Chapter~\ref{ch:joint}) with $a>0$, stationary
initialisation and stationary linear common-report profiles (parts~B
and~E): $d\mu=-a\mu\,dt+\sqrt\Sigma\,dW^\mu$, informed rate
$x=b(\hat\mu-p)$, $dQ=x\,dt+\sigma_z\,dW$, $dp=-ap\,dt+\lambda\,dQ$, with
$\lambda>0$. Write
\[
 s=\Ex(\mu-\hat\mu)^2,\quad g=\Ex(\hat\mu-p)^2,\quad V=s+g,\quad
 m=\lambda\sigma_z^2 .
\]
Bayes consistency gives $\lambda=bg/\sigma_z^2$ and
$\lambda^2\sigma_z^2=\Sigma-2aV$.

\begin{proposition}[The public law]\label{id:prop:public}
The law of $(p,Q)$ depends on the parameters only through
$(a,\sigma_z,\lambda)$, and it determines all three:
\[
 \sigma_z^2=\frac{[Q]_H}{H},\qquad\lambda=\frac{[p,Q]_H}{[Q]_H},\qquad
 a=\frac{\lambda^2\sigma_z^2}{2\operatorname{Var}p}.
\]
Consequently $m=\lambda\sigma_z^2$ is identified: it equals the expected
gross trading gain of the informed per unit time, the maximal rent
$c(V)=\sigma_z\sqrt{\Sigma-2aV}$ of the joint theorem, and the expected loss
of noise traders.
\end{proposition}
\begin{proof}
Since $\Ex[x_t\mid\mathcal Q_t]=b(\Ex[\hat\mu_t\mid\mathcal Q_t]-p_t)=0$,
the innovations theorem makes $Q/\sigma_z$ a Brownian motion in the public
filtration (the fixed-capacity stealth theorem of Law~IV). Then $p$ is the
Ornstein--Uhlenbeck process driven by $\lambda\,dQ$ with stationary variance
$\lambda^2\sigma_z^2/(2a)$. The identities follow, and
$\Ex[x(\mu-p)]=bg=m=c(V)$.
\end{proof}

The quadratic variations are determined on any time interval. The mean
reversion is different: a single finite path does not estimate $a$
consistently, so $a$ requires a long record or many independent stationary
segments.

\begin{theorem}[Observational equivalence]\label{id:thm:equiv}
Fix a public law, that is $(a,\sigma_z,\lambda)$ with $a>0$. For every
$V>0$, every $s\in(0,V)$ and every $N\ge1$ there is a unique $k>0$ such that
the economy with
\[
 \Sigma=\lambda^2\sigma_z^2+2aV,\qquad R=\rho(s)=\frac{\Sigma-2as}{s^2},
\]
has an active stationary linear equilibrium of $N$ insiders with that report
error and that public law: with $g=V-s$,
\begin{equation}\label{id:eq:k}
 k=\frac{g}{2\,(1+M_N(\lambda^2\sigma_z^2/g))^2},\qquad
 M_N(q)=\frac{q}{2\,[Na+(N-1)q]}.
\end{equation}
Public prices and order flow therefore identify none of
$V,\Sigma,s,R,N,k$, even when trading-stage equilibrium is imposed.
\end{theorem}
\begin{proof}
With $\kappa=2k$ the equilibrium equation of part~(E1) is
$\sqrt{g/\kappa}-1=M_N(\hat q)$, $\hat q=(A(s)-2ag)/g$, where
$A(s)=\Sigma-2as$. Here $A(s)-2ag=\Sigma-2aV=\lambda^2\sigma_z^2$, so the
equation is solved by exactly one $\kappa$, given by \eqref{id:eq:k}, and
$\kappa<g$. Then $A(s)=\lambda^2\sigma_z^2+2ag>4ak$, the existence condition,
and $s<V<\Sigma/(2a)$. Part~(E1) gives the equilibrium with
$\lambda=c(V)/\sigma_z^2$, and Proposition~\ref{id:prop:public} the law.
\end{proof}

The theorem sharpens the economic content of order-flow stealth: it is not
only that deviations are invisible; the whole cost structure is.

\begin{corollary}[Sharp bounds under solvency alone]\label{id:cor:solv}
Dropping optimality and requiring only solvency, the identified set of
$(V,s,N,k,f,\chi)$ given the public law, within common-report profiles with
research spending $\chi\rho(s)$, is
\begin{equation}\label{id:eq:solv}
 0<2k<V-s,\qquad Nf+\chi\rho(s)\le m\Big(1-\sqrt{\tfrac{2k}{V-s}}\Big),
\end{equation}
with $s>0$, $N\ge1$, $f\ge0$, $\chi>0$, $\Sigma=m^2/\sigma_z^2+2aV$. It is sharp.
In particular $Nf<m$ and $\chi R<m$; the ratio $4ak/\Sigma$ is below
$2aV/\Sigma=V/V_0$ whenever $V$ is known.
\end{corollary}
\begin{proof}
Necessity is part~A of the joint theorem, sharpness part~B, whose profile has
$\lambda=m/\sigma_z^2$ and therefore the stated public law.
\end{proof}

\section{Adding observations}\label{id:sec:add}

\subsection{A value anchor}
A \emph{value anchor} is an observation of the fundamental itself at some
dates: a settlement value, a later liquidation. With the pre-anchor price it
gives $V=\Ex(\mu-p)^2$ by stationarity and ergodicity, hence
$\Sigma=m^2/\sigma_z^2+2aV$ and $V_0=\Sigma/(2a)$. The anchor must not be
caused by the price.

\begin{proposition}[Noisy anchors]\label{id:prop:anchor}
Let $y=\mu+\eta$ with $\Ex\eta=0$, $\operatorname{Var}\eta=\tau_\eta^2$ and
$\eta$ independent of $(\mu,p)$. Then $\Ex(y-p)^2=V+\tau_\eta^2$. If
$\tau_\eta^2$ is unknown, the sharp identified set from this moment is
$V\in(0,\Ex(y-p)^2]$, hence
$\Sigma\in(m^2/\sigma_z^2,\;m^2/\sigma_z^2+2a\,\Ex(y-p)^2]$. With two anchors
whose errors are uncorrelated, $V=\Ex(y_1-p)(y_2-p)$.
\end{proposition}
\begin{proof}
Expand the squares; for sharpness take $\tau_\eta^2=\Ex(y-p)^2-V$ with
Gaussian $\eta$.
\end{proof}

Identification from two measurements with uncorrelated errors is the
classical repeated-measurement device of the errors-in-variables literature
\citep{kotlarski1967}; no novelty is claimed for it.

\subsection{Informed activity and the insider count}
Let $X=\Ex x^2$ be the variance rate of aggregate informed order flow (from
account-tagged trades), $T=\sum_iT_i$ total rented capacity and $K=kT$ the
total capacity rent paid per unit time.

\begin{theorem}[Point identification]\label{id:thm:point}
In the equilibrium class of Theorem~\ref{id:thm:equiv}, let the public law
and $N$ be known.
\begin{enumerate}
\item[(i)] Any one of $X,T,K$ identifies the trading gap $g$, by
\[
 X=\frac{m^2}{g},\qquad T=\frac{m\,(1+M_N(q))}{g},\qquad
 K=\frac{m}{2\,(1+M_N(q))},\qquad q=\frac{\lambda^2\sigma_z^2}{g},
\]
and hence $k$ by \eqref{id:eq:k}. No value anchor is needed.
\item[(ii)] With a value anchor, $s=V-g$, $\Sigma$ and $R=\rho(s)$ are
identified. The restriction $g<V$ is testable.
\item[(iii)] Under the research-club stage with an interior optimal report,
\[
 \chi=\frac{\Pi_N'(s)}{\rho'(s)},\qquad
 \Pi_N(s)=c(s+g_N(s))\Big(1-\sqrt{2k/g_N(s)}\Big),
\]
where the derivative holds $(a,\Sigma,\sigma_z,k,N)$ fixed. The candidate is
positive and unique. It is accepted only if $s$ is a global maximiser of
$\Pi_N-\chi\rho$ with $\Pi_N(s)-\chi\rho(s)>0$; otherwise the club model is rejected.
\item[(iv)] Under free entry the sharp identified set of the fixed charge is
$f\in(u_{N+1},u_N]$, with $u_N$ the per-member club value computed from the
identified parameters.
\end{enumerate}
\end{theorem}
\begin{proof}
(i) $x=b(\hat\mu-p)$ with $b=m/g$ gives $X=b^2g=m^2/g$. Part~(E1) has
$T=b\sqrt{g/(2k)}$, and $\sqrt{g/(2k)}=1+M_N(q)$; then
$K=kT=m\sqrt{2k/g}/2$. Each expression is strictly monotone in $g$: $q$ falls
in $g$ and $M_N$ is strictly increasing in $q$, so $X$ and $T$ fall and $K$
rises. (ii) Definitions. (iii) The club maximises $\Pi_N(s)-\chi\rho(s)$, so
$\Pi_N'=\chi\rho'$. Put $A=A(s)$ and $B=A-2ag_N=gq$. Implicit
differentiation of the gap equation gives $g_N'<0$ and
$B'=-2a(1+g_N')$ with
\[
 1+g_N'=\frac{L'+M_N'B/g^2}{L'+M_N'A/g^2}>0,\qquad
 L'=\frac{1}{2\sqrt{2kg}} .
\]
So $B$ and $g$ both fall with $s$, hence $\Pi_N'<0$; also $\rho'<0$. (iv) The
club equilibrium is $u_N\ge f>u_{N+1}$, and the trading path does not depend
on $f$ within that range.
\end{proof}

\begin{corollary}[Law~IV economy]\label{id:cor:lawfour}
If insiders observe $\mu$ (so $s=0$ and $g=V$), the public law, a value
anchor and $N$ identify $k$ by \eqref{id:eq:k} with $g=V$, and $X=m^2/V$,
$T$, $K$ become overidentifying restrictions.
\end{corollary}
\begin{proof}
Set $s=0$ in the equilibrium equation, which is the one in the Law~IV chapter.
\end{proof}

\paragraph{Fee flows.} If spending itself is observed, two identities are
pure accounting: $k=K/T$ and $f=(\text{fixed charges})/N$. Research spending
$C_R$ gives only $\chi\le C_R/R$, because part~A allows duplication, markup
and waste ($C_R\ge\chi R$); equality needs the assumption that there is none.
These identities hold only if the recorded payments are the model's payments.
A management fee, for instance, is not thereby a capacity rent.

\section{Laws I and II}\label{id:sec:laws12}

\paragraph{Law~II.} Its noise floor involves the total observation capacity
$\kappa=\rho+\bar Q/\sigma_z^2$, whose two parts enter only through their sum.
In the scalar case $V\ge w(\kappa,a,\Sigma)$ is equivalent to
$\kappa\ge(\Sigma-2aV)/V^2$. With the public law and an anchor this reads
$\kappa\ge m^2/(\sigma_z^2V^2)$: a lower bound, not a value. Neither the
record precision $\rho$ nor the capacity coefficient $\bar Q$ is identified
from it.

\paragraph{Law~I.} The law bounds the revelation leg
$\delta=m^{\mathrm{or}}-m^{\mathrm{pub}}$. A value anchor measures the sum of
revelation and filtering errors, which bounds $\Ex\delta^2$ from above only.
If tolerance has a sure cap $\bar T$, observed information spending $C$ and an
anchored error satisfy $2\Ex C\le\bar T\cdot(\text{anchored error in Sharpe
units})$. A violation rejects the hypotheses; compliance does not confirm
them. Conversely $C$ and the anchored error give a lower bound on the cap
$\bar T$. The split between revelation and filtering needs the oracle record,
which no market publishes.

\section{Locating a market on the regime map}\label{id:sec:map}

\paragraph{Coordinates.} Changing units of time, price and quantity leaves,
besides the count $N$, three dimensionless numbers in the stationary economy:
\[
 \alpha=\frac{4ak}{\Sigma},\qquad \varphi=\frac{Nf}{\sigma_z\sqrt\Sigma},
 \qquad \tau=\frac{\chi a^2}{\sigma_z\Sigma^{3/2}} .
\]
The one-lot economy has $(\nu\Delta,z)$.

\paragraph{Minimal datasets.} For the stationary equilibrium with $a>0$:
\begin{center}\small
\begin{tabular}{@{}llp{0.52\linewidth}@{}}
\toprule
Block & Observation & Adds \\
\midrule
D1 & long record of price and signed flow & $a,\sigma_z,\lambda,m$ \\
D2 & value anchor & $V,\Sigma,V_0$ \\
D3 & one of $X$, $T$, $K$ & with D4: $g$, $k$ (and with D2: $s,R$) \\
D4 & number of informed participants $N$ & with D3: $k$ \\
\bottomrule
\end{tabular}
\end{center}
\begin{proposition}[No block is redundant]\label{id:prop:minimal}
(a) D1, D3 and D4 identify $k$; dropping D3 leaves a continuum of $k$, while
dropping D4 leaves infinitely many values of $k$ under $X$ or $T$, and
$\lceil K/(m-2K)\rceil$ values under $K$ (at least two whenever $K>m/3$, in
particular whenever $N\ge2$; for $K\le m/3$ only $N=1$ is compatible).
(b) Identifying $(\alpha,\tau)$ and the interval for $\varphi$ by
Theorem~\ref{id:thm:point} uses D1--D4; without D2, $\Sigma$ is not identified.
\end{proposition}
\begin{proof}
(a) Sufficiency is Theorem~\ref{id:thm:point}(i). Without D3,
\eqref{id:eq:k} is strictly increasing in $g\in(0,\infty)$ and $g$ is free.
Without D4: under $X$, $g=m^2/X$ is fixed and $M_N(q)$ decreases strictly in
$N$, so $k$ increases strictly with $N$; under $T$, the root $g_N>0$ of
$m(1+M_N(\lambda^2\sigma_z^2/g))/g=T$ exists for every $N\ge1$ and decreases
strictly in $N$, so $k_N=m^2/(2T^2g_N)$ increases strictly with $N$; under
$K$, $M_N(q_N)=(m-2K)/(2K)$ has a root $q_N>0$ if and only if
$N<1+K/(m-2K)$, and across these $\lceil K/(m-2K)\rceil$ counts
$g_N=\lambda^2\sigma_z^2/q_N$ and $k_N=2K^2g_N/m^2$ decrease strictly in $N$.
(b) Theorem~\ref{id:thm:equiv}: given D1, and also $g$ and $N$, the pair
$(V,\Sigma)$ remains free along $\Sigma=m^2/\sigma_z^2+2aV$ with $V>g$.
\end{proof}
``Minimal'' is meant within these four blocks. It does not exclude that some
other observation, such as measured report accuracy, could replace one.

\paragraph{Procedure.} (1) From D1 compute $a,\sigma_z,m$. (2) From D3 and D4
solve for $g$ and $k$. (3) From D2 obtain $\Sigma$ and $s=V-g$; reject if
$s\notin(0,V)$. (4) Compute $\chi$ and check global optimality of $s$ and
positive club surplus.
(5) Compute $u_N,u_{N+1}$ and $F_c$ of part~D of the joint theorem. The market is
then at a point $(\alpha,\tau)$ with $\varphi$ in an interval, and its distance
to collapse satisfies
\[
 F_c-Nf\in[\,F_c-Nu_N,\;F_c-Nu_{N+1}).
\]
An observed active market already implies $\alpha<1$ and $Nf\le F_c$; these
are consequences of the model, not independent evidence for it.

For the one-lot economy the list is shorter: announcement dates and price
changes over at least two auctions on many comparable lots locate
$(\nu\Delta,z)$, with $z$ in the interval of Corollary~\ref{id:cor:kbounds};
signed flow adds $\sigma$ and converts $z$ into money.

\section{Limits}\label{id:sec:limits}

\begin{enumerate}
\item Every result is conditional on the model class. Identification is not
validation: beyond restrictions on the public law itself, the checks named
here are $0<s<V$, global optimality of $s$, and agreement with whichever of
$X,T,K$ were not used.
\item These are population statements. Estimation error, rates of
convergence, irregular sampling, microstructure noise, non-stationarity and
endogenous anchor dates are not treated.
\item Signed total order flow and account tags are assumed. Where trade signs
are inferred, or where informed accounts are classified from their own
profits, the identities above need not hold.
\item The stationary results require $a>0$. For $a=0$ the public law gives
$\Sigma=\lambda^2\sigma_z^2$ directly and leaves $V$ free; the research-club
stage is not well posed there.
\item Hidden entry, nonlinear or history-dependent equilibria, heterogeneous
signals, jumps and time-varying capacity are outside this map. Several of
them break the inversion \eqref{id:eq:ninv} or the gap equation.
\item The proofs rest on Theorem~U, Theorem~T(E) and the joint budget
theorem of Chapter~\ref{ch:joint}. Earlier identification results rely on intermittent information events or
on episodes: the permanent-impact decomposition of \citet{hasbrouck1991},
the arrival model of \citet{easleykieferoharapaperman1996} and the
structural model of \citet{odderswhiteready2006}. The closest theoretical
benchmark is \citet{backcrottyli2018}, who show in a finite-horizon model
with an information event of probability $\alpha\in(0,1)$ that neither
returns alone nor order flow alone identifies information asymmetry, while
the two jointly do across episodes. Theorem~\ref{id:thm:lot} is of that
kind for the geometric-deadline auction with $n$ insiders.
Theorem~\ref{id:thm:equiv} is the opposite statement for a stationary
market: there the joint law of prices and signed order flow identifies no
cost parameter. \citet{collindufresnefos2015} find, in trades tagged to
activist filers, that public price and flow measures fail to detect
informed trading, and \citet{kacperczykpagnotta2019,kacperczykpagnotta2024}
use enforcement records; both are instances of the auxiliary records of
Section~\ref{id:sec:add}. A targeted search found no prior statement of
Theorems~\ref{id:thm:lot}, \ref{id:thm:equiv} and~\ref{id:thm:point} or of
Proposition~\ref{id:prop:minimal}; the entry bounds and the two-anchor
formula are known principles and are not claimed. The algebraic inversions, the observational equivalence and the sharp
identified sets are formalized in the Lean module
\texttt{IdentificationCore} (Section~\ref{lean:sec:standalone}), with the
public moments and the stationary payoff entering as definitions.
\end{enumerate}
\endgroup

\part*{Companion: Empirical Diagnostics and Pre-Registration}\addcontentsline{toc}{part}{Companion: Empirical Diagnostics and Pre-Registration}
% Note printed on the part page of the companion part.
\thispagestyle{empty}
\begin{center}
\begin{minipage}{0.82\linewidth}
\small
\noindent\emph{Status of this part.}
Chapters~\ref{ch:empirical} and~\ref{ch:prereg} are a companion to the
theory and stand apart from it. No theorem of the monograph depends on
them. Chapter~\ref{ch:empirical} reports descriptive diagnostics from
three data sets, none of which varies a primitive of the theory
exogenously, and the principal data-quality check of the fund-filing
study is not met. Chapter~\ref{ch:prereg} is an analysis plan with
simulated power; it has not been run and reports no empirical result.
A reader interested only in the theory can pass from
Chapter~\ref{ch:identification} to Chapter~\ref{ch:lean-boundary}
without loss.
\end{minipage}
\end{center}
\clearpage

% Empirical diagnostics
% Requires: amsmath, booktabs.

\chapter{Empirical diagnostics}
\label{ch:empirical}

The theory in this monograph makes statements about how far prices sit from fundamentals and about who bears the cost of closing that distance. None of the three data sets in this chapter can test those statements causally. Nothing in them varies research cost, capacity, or fundamental variance exogenously, and none identifies a structural parameter of the model. What they can do is narrower: show how large pricing errors are in markets where the terminal payoff is observed exactly, and check whether disclosed fund fees pass through to net returns one for one. The chapter reports those measurements as calibration and accounting diagnostics, with their failures stated alongside their successes.

Three settings are covered. Section~\ref{sec:emp-kalshi} and Section~\ref{sec:emp-poly} use binary event contracts on Kalshi and Polymarket, where the payoff $y\in\{0,1\}$ is known at resolution and the pricing error needs no asset-pricing model. Section~\ref{sec:emp-ncsr} uses fee and return disclosures of 205 U.S.\ registered fund trusts filed with the SEC on Form N-CSR. Section~\ref{sec:emp-interpretation} states what the diagnostics do and do not show, and Section~\ref{sec:emp-repro} lists which data and code are absent from the public repository.

\section{Conventions}
\label{sec:emp-conventions}

For a binary contract $i$ with pre-resolution price $q_i\in[0,1]$ and outcome $y_i\in\{0,1\}$, the squared error is $(y_i-q_i)^2$ and the Brier score of a cohort is its mean. The identity
\begin{equation}
(y-q)^2 \;=\; q(1-q) + (y-q)(1-2q)
\label{eq:emp-brier-identity}
\end{equation}
separates the error a calibrated price would carry, $q(1-q)$, from a term with mean zero under calibration. The \citet{murphy1973} decomposition over ten price bins writes the binned Brier score as $\mathrm{REL}-\mathrm{RES}+\mathrm{UNC}$, where reliability $\mathrm{REL}$ measures miscalibration, resolution $\mathrm{RES}$ measures how much prices discriminate between outcomes, and $\mathrm{UNC}=\bar y(1-\bar y)$.

The cost-adjusted error is
\begin{equation}
D_M \;=\; \frac{1}{n}\sum_{i=1}^{n}\bigl[(y_i-q_i)^2 - 2c_i\bigr],
\label{eq:emp-dm}
\end{equation}
where $c_i$ is a half-spread proxy for the cost of trading against the price. On Kalshi $c_i=0.010$ (one cent) unless stated otherwise. On Polymarket $c_i=\max(0.0005,\ \tfrac12\,\mathrm{spread}_i)$. $D_M$ is a descriptive margin between realized squared error and a round-trip cost allowance. It is not an estimate of an arbitrage profit, and its sign depends on the cost proxy, as Table~\ref{tab:emp-kalshi-cost} shows.

Contracts on the same event are not independent. All standard errors in the prediction-market sections are Liang--Zeger CR1 cluster-robust by event, with $G/(G-1)$ scaling and $G-1$ degrees of freedom, where $G$ is the number of events. All standard errors in the fund section are CR1 clustered by trust (SEC CIK). The design effect $\mathrm{DEFF}$ is the ratio of the clustered to the independent-sampling variance. Fund returns are average annual total returns in percent, as disclosed, and active return is fund return minus the disclosed benchmark return in percentage points.

\section{Kalshi event contracts}
\label{sec:emp-kalshi}

\subsection{Sample}

The sample contains settled Kalshi event contracts retrieved from the exchange's public read-only API in December 2026. Multi-leg combination contracts are excluded, as are 14{,}271 contracts with a lifetime under one day. The result is 12{,}841 contracts in 1{,}521 events. A subsample with one contract per event (1{,}521 contracts) removes within-event dependence.

Three features of this definition limit what the sample can show. First, for 12{,}779 of the 12{,}841 contracts (99.5\%) the price $q_i$ is the exchange's reported previous price, not a quote sampled at a fixed time before resolution. The time at which that field was last updated relative to the resolution of the outcome is not recorded, so it may postdate information that settled the contract. This is a look-ahead risk: to the extent it is present, squared errors are biased toward zero. Second, the forecast horizon differs across contracts and is not controlled, so every statistic below averages over an unknown mixture of horizons. Third, the 14{,}271 excluded short-lived contracts outnumber the retained ones, and nothing reported here describes their pricing errors.

\subsection{Calibration}

Table~\ref{tab:emp-kalshi} reports the diagnostics. Across all contracts the Brier score is $0.02892$ against a calibrated-price benchmark $\overline{q(1-q)}=0.04584$: a ratio of $0.631$ and a gap of $-0.01692$. The realized squared error is thus 36.9\% below the level calibrated prices would carry, a shortfall in the direction that the look-ahead risk of the previous-price field would produce, and the data cannot separate the two readings. Reliability error is $0.0027$ against resolution $0.2209$: prices discriminate between outcomes far more than they are miscalibrated. At the one-cent cost proxy $D_M=+0.00892$ with clustered standard error $0.00159$ (one-sided 95\% lower bound $+0.00630$). In the one-per-event subsample the Brier score is $0.05002$ against $\overline{q(1-q)}=0.05321$ (ratio $0.940$, gap $-0.00319$), and $D_M=+0.03002$ (standard error $0.00411$). Dropping any single event leaves the sign of $D_M$ unchanged in both cohorts (0 of 1{,}521 sign changes). No share of squared error held by the largest contracts is reported, because contract-level concentration shares cannot be independently checked without the raw contract rows, which are absent from the public repository.

\begin{table}[t]
\centering
\caption{Kalshi calibration diagnostics. $n$ contracts, $G$ events, cost proxy $c=0.010$, CR1 event-clustered standard errors. ``Macro, finance, weather'' also includes 1{,}241 commodities and crypto contracts across 50 events not listed as separate sub-rows.}
\label{tab:emp-kalshi}
\small
\setlength{\tabcolsep}{4pt}
\begin{tabular}{lrrrrrrrrr}
\toprule
Cohort & $n$ & $G$ & Brier & $\overline{q(1-q)}$ & $D_M$ & SE & DEFF & REL & RES \\
\midrule
All contracts          & 12{,}841 & 1{,}521 & 0.02892 & 0.04584 & $+0.00892$ & 0.00159 & 2.61 & 0.0027 & 0.2209 \\
One per event          & 1{,}521  & 1{,}521 & 0.05002 & 0.05321 & $+0.03002$ & 0.00411 & 1.00 & 0.0051 & 0.2038 \\
Macro, finance, weather & 6{,}298 & 406     & 0.01066 & 0.03000 & $-0.00934$ & 0.00164 & 4.00 & 0.0013 & 0.2357 \\
\quad Economics        & 175      & 18      & 0.08170 & 0.05585 & $+0.06170$ & 0.03853 & 6.33 & 0.0230 & 0.1781 \\
\quad Financials       & 3{,}573  & 119     & 0.01407 & 0.04035 & $-0.00593$ & 0.00175 & 2.21 & 0.0027 & 0.2389 \\
\quad Climate and weather & 1{,}309 & 219   & 0.00016 & 0.01030 & $-0.01984$ & 0.00005 & 1.01 & 0.0002 & 0.1388 \\
\bottomrule
\end{tabular}
\end{table}

\subsection{Sensitivity to the cost proxy}

In the macroeconomic, financial, and weather categories the sign of $D_M$ is negative at the one-cent proxy and is set by the proxy, not by the data alone (Table~\ref{tab:emp-kalshi-cost}). Daily temperature contracts settle with squared error $0.00016$, below any positive cost allowance considered, so $D_M<0$ there at every proxy. Financial contracts change sign between $c=0.010$ and $c=0.005$. The Economics category has 175 contracts in 18 events and a standard error of $0.0385$; it supports no conclusion. $D_M$ on Kalshi should accordingly be read as a statement about the chosen cost allowance as much as about prices.

\begin{table}[t]
\centering
\caption{Kalshi $D_M$ under three half-spread proxies. One-sided $p$-values for $H_0\colon D_M\ge 0$ in parentheses.}
\label{tab:emp-kalshi-cost}
\small
\begin{tabular}{lrrrrr}
\toprule
Slice & $n$ & $G$ & $c=0.010$ & $c=0.005$ & $c=0.001$ \\
\midrule
Macro, finance, weather & 6{,}298 & 406 & $-0.00934$ (0.0000) & $+0.00066$ (0.6549) & $+0.00866$ (1.0000) \\
Economics               & 175     & 18  & $+0.06170$ (0.9361) & $+0.07170$ (0.9599) & $+0.07970$ (0.9729) \\
Financials              & 3{,}573 & 119 & $-0.00593$ (0.0005) & $+0.00407$ (0.9890) & $+0.01207$ (1.0000) \\
Climate and weather     & 1{,}309 & 219 & $-0.01984$ (0.0000) & $-0.00984$ (0.0000) & $-0.00184$ (0.0000) \\
\bottomrule
\end{tabular}
\end{table}

\subsection{Limits}

The Kalshi panel has no quote snapshots at matched horizons before resolution. It cannot show how error changes as resolution approaches, and the mixture of horizons behind $q_i$ is unknown. The cost proxy is a constant, not an observed spread. The sample is the set of events the public API returned as settled at retrieval time.

\section{Polymarket}
\label{sec:emp-poly}

\subsection{Horizon calibration}

The universe is 8{,}326 resolved binary markets in 400 events. For each market the price of the YES token is taken from Polymarket's public price-history endpoint at 24 hours and at 168 hours before resolution. No market is excluded on the basis of information observed after resolution. Prices are available for 6{,}953 markets in 398 events at $T-24\mathrm{h}$ and for 4{,}374 markets in 321 events at $T-168\mathrm{h}$.

\begin{table}[t]
\centering
\caption{Polymarket calibration at two horizons before resolution. $\bar y$ is the share of markets resolving YES. CR1 event-clustered standard errors.}
\label{tab:emp-poly}
\small
\setlength{\tabcolsep}{5pt}
\begin{tabular}{lrrrrrrrrr}
\toprule
Cohort & $n$ & $G$ & $\bar y$ & Brier & $\overline{q(1-q)}$ & $D_M$ & SE & REL & RES \\
\midrule
$T-24\mathrm{h}$, all markets   & 6{,}953 & 398 & 0.190 & 0.06923 & 0.07146 & $+0.06573$ & 0.00617 & 0.0003 & 0.0842 \\
$T-24\mathrm{h}$, one per event & 398     & 398 & 0.302 & 0.09555 & 0.08864 & $+0.09307$ & 0.00856 & 0.0021 & 0.1165 \\
$T-168\mathrm{h}$, all markets  & 4{,}374 & 321 & 0.134 & 0.05082 & 0.04997 & $+0.04856$ & 0.00522 & 0.0007 & 0.0643 \\
$T-168\mathrm{h}$, one per event & 321    & 321 & 0.268 & 0.11700 & 0.08775 & $+0.11424$ & 0.01233 & 0.0050 & 0.0803 \\
\bottomrule
\end{tabular}
\end{table}

Table~\ref{tab:emp-poly} reports the cohorts. Reliability error is small at both horizons ($0.0003$ and $0.0007$ across all markets), and the Brier score is within a few percent of $\overline{q(1-q)}$: the squared error is close to what a calibrated price would carry. The design effects are large ($10.91$ at $T-24\mathrm{h}$ and $5.18$ at $T-168\mathrm{h}$), so the event count, not the market count, governs precision.

The two unmatched cohorts differ in composition, and the $T-24\mathrm{h}$ cohort has the higher Brier score ($0.06923$ against $0.05082$) because it contains 2{,}579 markets with no price one week out. The comparison that holds composition fixed uses the 4{,}374 markets in 321 events observed at both horizons. On that matched panel the Brier score falls from $0.05082$ at $T-168\mathrm{h}$ to $0.03525$ at $T-24\mathrm{h}$, a paired difference of $-0.01557$ (clustered standard error $0.00317$, $t=-4.905$, $p=1.49\times10^{-6}$), or 30.6\% of the week-ahead level. At the event level the mean change is $-0.03516$ ($t=-4.765$, $p=2.87\times10^{-6}$), the median change is $-0.00036$, and the error falls in 228 events, rises in 76, and is unchanged in 17. The mean improvement is thus concentrated in a minority of events with large week-ahead errors; for the typical event the change is close to zero.

\subsection{Trading volume and error}

At $T-24\mathrm{h}$ the lowest volume quartile has roughly twice the squared error of the other three (Table~\ref{tab:emp-poly-vol}). Across markets the rank correlation between volume and squared error is $\rho=-0.2669$ and between volume and quoted spread $\rho=-0.1096$. The relation is not monotone across the upper three quartiles, and volume is not randomly assigned: thinly traded markets differ from heavily traded ones in topic, horizon, and outcome base rate. The association is cross-sectional and descriptive.

\begin{table}[t]
\centering
\caption{Polymarket error at $T-24\mathrm{h}$ by trading-volume quartile.}
\label{tab:emp-poly-vol}
\small
\begin{tabular}{lrrrrrr}
\toprule
Quartile & Median volume (USD) & $n$ & $G$ & Brier & $D_M$ & SE \\
\midrule
Q1 (lowest)  & 15{,}601      & 1{,}739 & 113 & 0.11407 & $+0.10592$ & 0.01145 \\
Q2           & 385{,}642     & 1{,}738 & 196 & 0.04928 & $+0.04755$ & 0.00734 \\
Q3           & 1{,}602{,}495 & 1{,}738 & 260 & 0.06028 & $+0.05723$ & 0.00652 \\
Q4 (highest) & 9{,}291{,}861 & 1{,}738 & 379 & 0.05327 & $+0.05218$ & 0.00499 \\
\bottomrule
\end{tabular}
\end{table}

\subsection{Order-book spreads, horizon, and tick size}
\label{sec:emp-poly-depth}

A square-root relation between quoted spread and remaining time to resolution, $\mathrm{spread}\propto\sqrt{T-t}$, is a natural candidate regularity. The order-book data do not support it. Two snapshots of live two-sided order books are used: a reference sample of 75 books in 75 events (from an 80-book pull) with remaining horizons from 9.8 to 1{,}105.8 days, and a horizon-stratified sample of 292 books in 207 events (the two-sided books from a separate 310-book pull, 18 one-sided or empty books excluded) with horizons from 0.09 to 1{,}105.8 days.

On the reference sample a univariate regression of log spread on log remaining horizon has slope $+0.4997$ (standard error $0.0735$, $R^2=0.386$), which by itself looks like the square-root law. The same regression with log tick size as the dependent variable has slope $+0.4041$ (standard error $0.0543$, $R^2=0.405$). Polymarket switches a market's tick (reported on each order-book response) from $0.01$ to $0.001$ once its price enters the tails below $0.04$ or above $0.96$ (often retaining $0.001$ if the price moves back inward), and the short-horizon books in this sample are concentrated in those tails. Once $\log\bigl(p(1-p)\bigr)$ and log tick size enter the regression, the horizon slope is $+0.1362$ (standard error $0.0701$, $p=0.056$ against zero, $p=1.79\times10^{-6}$ against $0.5$) and $R^2$ rises to $0.715$. The univariate slope is mostly an artifact of the discrete tick rule.

The stratified sample, in which tick size is unrelated to horizon (slope $-0.0439$, $p=0.085$), gives the same answer directly (Table~\ref{tab:emp-poly-depth}). The horizon elasticity of the spread is $+0.068$ and that of the price impact of a \$1{,}000 order is $+0.107$; a value of $0.5$ is rejected in every specification. What the spread does scale with is the square root of the binary outcome variance: its elasticity with respect to $p(1-p)$ is $+0.515$ (standard error $0.040$), not distinguishable from $0.5$ ($p=0.71$). For \$1{,}000 price impact the corresponding elasticity is $+0.375$ without category fixed effects and $+0.533$ with them.

\begin{table}[t]
\centering
\caption{Polymarket order-book regressions (log--log, CR1 event-clustered standard errors in parentheses). $\hat\lambda_{1000}$ is the average slippage per dollar of a \$1{,}000 order walked through both sides of the book.}
\label{tab:emp-poly-depth}
\small
\begin{tabular}{llrrrrr}
\toprule
Sample & Dependent variable & $n$ & $G$ & $\hat\beta_{\log(T-t)}$ & $\hat\beta_{\log p(1-p)}$ & $R^2$ \\
\midrule
Reference  & Spread                       & 75  & 75  & $+0.4997$ (0.0735) & n/a                & 0.386 \\
Reference  & Tick size                    & 75  & 75  & $+0.4041$ (0.0543) & n/a                & 0.405 \\
Reference  & Spread, with tick control    & 75  & 75  & $+0.1362$ (0.0701) & $+0.4924$ (0.1008) & 0.715 \\
Stratified & Spread                       & 292 & 207 & $+0.0682$ (0.0238) & $+0.5149$ (0.0401) & 0.290 \\
Stratified & $\hat\lambda_{1000}$         & 236 & 155 & $+0.1072$ (0.0359) & $+0.3749$ (0.0724) & 0.156 \\
Stratified & $\hat\lambda_{1000}$, category effects & 236 & 155 & $+0.0512$ (0.0394) & $+0.5329$ (0.0715) & 0.307 \\
\bottomrule
\end{tabular}
\end{table}

Execution cost differs more across market categories than across horizons. The round-trip cost of a \$1{,}000 order, in probability points, is $0.0179$ in sports, $0.0232$ in macro and finance, $0.0329$ in politics and elections, $0.0339$ in popular culture, $0.0380$ in crypto, and $0.0693$ in science and technology (8 events only).

\subsection{Limits}

The order-book data are single cross-sectional snapshots, not panels that follow a contract toward resolution, so the horizon elasticities compare different contracts. Of the 292 stratified books, 56 cannot fill \$1{,}000 on at least one side and drop out of the price-impact regressions; these are mostly contracts priced near zero. The calibration panel covers resolved markets in a fixed set of 400 events and two horizons only.

\section{SEC EDGAR N-CSR fee accounting across 205 trusts}
\label{sec:emp-ncsr}

\subsection{Sample}

Form N-CSR shareholder reports tag, for each share class, the average annual total return over one, five, and ten years, the same returns for a regulatory broad-based index, optionally the returns of an additional index closer to the fund's style, and the expense ratio of the latest fiscal year. The sample parses 217 filings and obtains matched data for 205 trusts: 11{,}688 share-class by horizon rows with a broad-index return, of which 8{,}731 rows in 155 trusts also carry an additional index. Filing dates run from 29 August 2024 to 7 December 2026 and fiscal year-ends from 30 June 2024 to 30 September 2026. By mandate, 7{,}307 rows (132 trusts) are equity funds and 2{,}351 rows (67 trusts) are bond funds; 1{,}977 rows are unclassified and 53 are balanced. Restricting to the standard one-, five-, and ten-year horizons and deduplicating repeated `(trust, class, period-end)` records (every retained row carries an expense ratio in $[0,5\%]$) yields 9{,}190 broad-index rows across the three horizons, including the 5{,}914 equity and 1{,}849 bond rows ($n_{\mathrm{full}}$, retaining unlinked rows paired by filing order) in Tables~\ref{tab:emp-active} and~\ref{tab:emp-fe}; Table~\ref{tab:emp-fe} then estimates within-fund slopes on uniquely linked multi-class funds ($n_{\mathrm{link}}$ and $n_{\mathrm{ns}}$). The sample has no CRSP link, no monthly returns, and no funds that were liquidated or merged before the filing date.

\subsection{Active returns and the choice of benchmark}

Table~\ref{tab:emp-active} reports mean active returns. Against the broad index, equity funds trail by $4.87$, $4.53$, and $3.07$ percentage points per year at one, five, and ten years, and bond funds lead by $0.92$, $1.95$, and $1.45$. Against the additional style index, equity funds trail by $2.75$, $1.71$, and $0.62$, and bond funds trail by $1.19$, $0.89$, and $0.53$.
These style-index means use all rows, including the 2{,}038 style rows
(23.34\%) that are not uniquely linked to an index and are paired by
filing order (Section~\ref{sec:emp-linkage}); they have not been
recomputed on the 6{,}693 uniquely linked rows. On a separate sample of
110 filings with strict matching, none of the six style-index means
differs significantly from zero (Table~\ref{ha:tab:strict} in
Appendix~\ref{app:supplement}). The negative style-index means are
therefore not established as robust to the linkage rule.

\begin{table}[t]
\centering
\caption{Mean net active return (percentage points per year) against the broad index and against the additional style index. $n$ rows, $G$ trusts, CR1 trust-clustered $t$-statistics. Gross adds back the latest-year expense ratio.}
\label{tab:emp-active}
\small
\begin{tabular}{lllrrrrrr}
\toprule
Mandate & Benchmark & Horizon & $n$ & $G$ & Net active & $t$ & Share beating & Gross active \\
\midrule
Equity & Broad & 1Y  & 2{,}122 & 132 & $-4.8694$ & $-6.90$  & 0.246 & $-3.9028$ \\
Equity & Broad & 5Y  & 2{,}026 & 131 & $-4.5344$ & $-11.94$ & 0.119 & $-3.5678$ \\
Equity & Broad & 10Y & 1{,}766 & 128 & $-3.0702$ & $-15.08$ & 0.149 & $-2.0779$ \\
Equity & Style & 1Y  & 1{,}578 & 101 & $-2.7528$ & $-3.82$  & 0.305 & $-1.7633$ \\
Equity & Style & 5Y  & 1{,}494 & 100 & $-1.7083$ & $-5.05$  & 0.278 & $-0.7175$ \\
Equity & Style & 10Y & 1{,}301 & 97  & $-0.6226$ & $-3.20$  & 0.333 & $+0.3832$ \\
Bond   & Broad & 1Y  & 670     & 67  & $+0.9211$ & $+2.22$  & 0.557 & $+1.6547$ \\
Bond   & Broad & 5Y  & 632     & 64  & $+1.9509$ & $+7.32$  & 0.698 & $+2.6872$ \\
Bond   & Broad & 10Y & 547     & 62  & $+1.4473$ & $+5.65$  & 0.678 & $+2.2060$ \\
Bond   & Style & 1Y  & 497     & 53  & $-1.1874$ & $-3.42$  & 0.423 & $-0.4425$ \\
Bond   & Style & 5Y  & 458     & 50  & $-0.8878$ & $-4.46$  & 0.341 & $-0.1373$ \\
Bond   & Style & 10Y & 394     & 49  & $-0.5307$ & $-3.19$  & 0.350 & $+0.2371$ \\
\bottomrule
\end{tabular}
\end{table}

The sign of the bond result is a property of the benchmark, not of the funds. On the identical bond share classes that report both indices, moving from the broad to the style index lowers mean active return by $1.97$, $3.15$, and $2.08$ percentage points at the three horizons ($t=-3.72$, $-9.30$, $-6.74$). The broad index for most bond funds is an aggregate investment-grade index, which is a poor match for credit, high-yield, or short-duration mandates. The positive broad-index figure is therefore a benchmark mismatch and carries no evidence of skill. The same effect runs the other way for equity funds, where the style index raises mean active return by $2.18$, $3.28$, and $2.71$ points.

Adding the latest-year expense ratio back to net returns gives implied gross active returns against the style index of $+0.38$ (equity, $t=1.94$, $p=0.055$) and $+0.24$ (bond, $t=1.40$, $p=0.169$) at ten years: not distinguishable from zero. This matches the pattern in \citet{famafrench2010} qualitatively. It is not a replication, because the expense ratio is the latest year's only, the returns are not risk-adjusted, and the sample excludes dead funds.

A pooled regression of net style-matched active return on the expense ratio across funds gives slopes of $-2.94$, $-1.74$, and $-1.08$ for equity funds at one, five, and ten years (trust-clustered standard errors $0.66$, $0.72$, $0.33$), and $-1.32$, $-0.15$, and $+0.13$ for bond funds (standard errors $0.90$, $0.28$, $0.41$), with $R^2$ below $0.05$ throughout. These pooled slopes mix the fee itself with whatever differs between cheap and expensive portfolios and are imprecise; they are reported for completeness. The one-, five-, and ten-year returns are nested windows ending on the same date, so the high cross-horizon correlations of active return in the data (rank correlations between $0.50$ and $0.87$) describe overlap and say nothing about persistence out of sample.

\subsection{Linking each share class to its benchmark}
\label{sec:emp-linkage}

Every regression in this section depends on pairing a share-class return with the correct index return inside a filing that often reports several funds and several indices. A row counts as linked when the filing's own structure (the presentation and label linkbases, or the inline XBRL table that contains the fact) identifies exactly one index for that share class without any heuristic and without using document order to break ties. Table~\ref{tab:emp-linkage} gives the coverage.

\begin{table}[t]
\centering
\caption{Benchmark linkage coverage in the 205-trust panel.}
\label{tab:emp-linkage}
\footnotesize
\begin{tabular}{lrrl}
\toprule
Quantity & Count & Share & Note \\
\midrule
Linkbases retrieved and hash-verified & 205 / 205 & 100.0\% & 183 embedded schema, 22 standalone \\
Trusts parsed from inline XBRL tables & 139 / 139 & 100.0\% & \\
Broad-index alias members mapped & 1{,}141 / 1{,}141 & 100.0\% & \\
Broad rows uniquely linked & 10{,}557 / 11{,}688 & 90.32\% & target 95\%; 1{,}131 unlinked \\
Style rows uniquely linked & 6{,}693 / 8{,}731 & 76.66\% & target 90\%; 2{,}038 unlinked \\
Ceiling under a single-index rule, broad & 10{,}689 / 11{,}688 & 91.45\% & \\
Ceiling under a single-index rule, style & 7{,}647 / 8{,}731 & 87.58\% & \\
\bottomrule
\end{tabular}
\end{table}

Neither coverage target is met. Of the 1{,}131 unlinked broad rows, 999 sit in tables that report two to five broad indices for one fund and 132 have no broad-index fact in the table. Of the 2{,}038 unlinked style rows, 1{,}084 sit in tables with several additional indices, 850 have no additional-index fact in the table, 59 lack an HTML table, and 45 show a linkbase mismatch. Because some of these rows have no single correct index at all, the highest coverage attainable under a one-index-per-class rule is 91.45\% (broad) and 87.58\% (style), both below the targets. Among the 155 trusts with a style index, 81 are fully linked, 64 partly, and 10 not at all.

\subsection{Within-fund fee slopes}
\label{sec:emp-fe}

Share classes of one fund hold the same portfolio and differ in fees. With a fixed effect for each fund (trust and fund name), the regression
\begin{equation}
\text{active}_{ij} \;=\; \alpha_j + \beta\,\text{fee}_{ij} + \varepsilon_{ij}
\label{eq:emp-fe}
\end{equation}
for class $i$ of fund $j$ compares classes of the same portfolio against the same index. If the disclosed expense ratio is the only difference between classes, then $\beta=-1$ to first order. This is an accounting identity about fee subtraction within a portfolio, and it is exact only when the fee is subtracted from the return. Fees accrue on net assets, so over a period with gross return $r$ and a constant fee $f$ the net return is $(1+r)(1-f)-1$ up to terms of second order in $f$, and the within-portfolio slope is $-(1+r)$ to the same order: where gross returns are positive, fee accounting by itself implies a slope steeper than $-1$ by about the gross return. The test of $\beta=-1$ below is a test of the first-order version. The identity is silent on whether managers have skill, on whether fees are set competitively, and on any structural quantity in the theory. Benchmark error common to all classes of a fund is absorbed by $\alpha_j$, so a slope near $-1$ does not validate the benchmark assignment either. The slope is associational.

Table~\ref{tab:emp-fe} reports $\hat\beta$ on the uniquely linked rows, estimated by exact within-fund demeaning on funds with at least two classes. At five and ten years the estimates lie between $-1.08$ and $-0.98$ with trust-clustered standard errors between $0.009$ and $0.019$, and within $R^2$ between $0.67$ and $0.93$. The identity does not hold exactly everywhere. All four one-year slopes are steeper than $-1$ ($-1.28$ to $-1.45$) and reject $\beta=-1$. So do four of the eight longer-horizon cells: broad equity at five years ($-1.059$, $p=3.1\times10^{-5}$), style equity at five years ($-1.080$, $p=1.2\times10^{-6}$), style bond at five years ($-1.024$, $p=0.0099$), and style equity at ten years ($-1.039$, $p=0.042$). The expense ratio is the latest fiscal year's and is applied to all three horizons, which is exact only for one year; the one-year window is also a single fiscal year with wide dispersion of active returns. Compounding of the kind described above moves the slope by about the gross return of the window and has not been separated from these two sources, so the reason for the one-year excess is not established and the rejections at five and ten years are not evidence against one-for-one fee accounting.

\begin{table}[t]
\centering
\caption{Within-fund fixed-effects fee slope $\hat\beta$ on uniquely linked rows. $n_{\mathrm{full}}$ all rows, $n_{\mathrm{link}}$ uniquely linked rows, $n_{\mathrm{ns}}$ linked rows in funds with at least two classes, $G$ trusts among them. CR1 trust-clustered standard errors. $p_{-1}$ tests $\beta=-1$.}
\label{tab:emp-fe}
\small
\begin{tabular}{lllrrrrrrrr}
\toprule
Bench. & Mandate & Hor. & $n_{\mathrm{full}}$ & $n_{\mathrm{link}}$ & $n_{\mathrm{ns}}$ & $G$ & $\hat\beta$ & SE & $p_{-1}$ & Within $R^2$ \\
\midrule
Broad & Bond   & 1Y  & 670     & 599     & 526     & 54  & $-1.2892$ & 0.0782 & 0.0005 & 0.211 \\
Broad & Bond   & 5Y  & 632     & 561     & 492     & 52  & $-1.0092$ & 0.0113 & 0.4163 & 0.803 \\
Broad & Bond   & 10Y & 547     & 484     & 419     & 50  & $-0.9803$ & 0.0164 & 0.2334 & 0.919 \\
Broad & Equity & 1Y  & 2{,}122 & 1{,}886 & 1{,}756 & 109 & $-1.3533$ & 0.0823 & $<0.0001$ & 0.108 \\
Broad & Equity & 5Y  & 2{,}026 & 1{,}792 & 1{,}679 & 108 & $-1.0588$ & 0.0135 & $<0.0001$ & 0.669 \\
Broad & Equity & 10Y & 1{,}766 & 1{,}554 & 1{,}455 & 105 & $-1.0279$ & 0.0182 & 0.1293 & 0.846 \\
Style & Bond   & 1Y  & 497     & 384     & 337     & 39  & $-1.2838$ & 0.0886 & 0.0027 & 0.230 \\
Style & Bond   & 5Y  & 458     & 357     & 309     & 38  & $-1.0242$ & 0.0089 & 0.0099 & 0.816 \\
Style & Bond   & 10Y & 394     & 313     & 269     & 38  & $-0.9881$ & 0.0170 & 0.4900 & 0.931 \\
Style & Equity & 1Y  & 1{,}578 & 1{,}101 & 1{,}038 & 77  & $-1.4533$ & 0.0997 & $<0.0001$ & 0.124 \\
Style & Equity & 5Y  & 1{,}494 & 1{,}057 & 1{,}000 & 77  & $-1.0798$ & 0.0151 & $<0.0001$ & 0.677 \\
Style & Equity & 10Y & 1{,}301 & 927     & 876     & 75  & $-1.0395$ & 0.0190 & 0.0415 & 0.855 \\
\bottomrule
\end{tabular}
\end{table}

Pooling all 205 trusts gives linked slopes of $-1.4830$, $-1.0749$, and $-1.0090$ against the broad index at one, five, and ten years, and $-1.5695$, $-1.0837$, and $-1.0127$ against the style index.

The estimates depend on restricting to linked rows. On all rows, with unlinked rows paired by their position in the filing, the broad bond slope is $-0.890$ (standard error $0.090$) at five years and $-0.834$ (standard error $0.110$) at ten years, with a within $R^2$ of $0.293$ at ten years against $0.919$ on linked rows. The precision of the linked estimates is conditional on linkage being correct and on the unlinked rows being ignorable, and the next subsection asks what follows when the second condition is dropped.

\subsection{Worst-case bounds for the unlinked rows}
\label{sec:emp-manski}

Between 10\% and 29\% of the rows in funds with at least two classes are unlinked, depending on the cell. Manski-type worst-case bounds \citep{manski1990} make no assumption about them. The linked rows are held at their observed active returns, each unlinked row is allowed to take any value in a stated support, and the smallest and largest attainable values of $\hat\beta$ in~\eqref{eq:emp-fe} are computed exactly by linear programming. Three supports are used: the full observed range of active returns in the cell, its 5th to 95th percentile range, and its 10th to 90th percentile range. The pre-specified check is whether the 5th to 95th percentile interval lies strictly below zero in each of eight cells (two benchmarks, two mandates, five and ten years), together with the two linkage coverage targets of Section~\ref{sec:emp-linkage}.

\begin{table}[t]
\centering
\caption{Worst-case bounds on the within-fund fee slope when unlinked rows range freely over the stated support. Share excl.\ is the fraction of multi-class rows that are unlinked. The final column records whether the $[P_5,P_{95}]$ interval lies strictly below zero.}
\label{tab:emp-manski}
\small
\begin{tabular}{lllrrccc}
\toprule
Bench. & Mandate & Hor. & $\hat\beta$ linked & Share excl. & Full range & $[P_5,P_{95}]$ & $<0$ \\
\midrule
Broad & Bond   & 5Y  & $-1.0092$ & 0.121 & $[-2.8577,\ +1.2250]$  & $[-1.7504,\ +0.0626]$ & No \\
Broad & Bond   & 10Y & $-0.9803$ & 0.123 & $[-1.9302,\ +0.2518]$  & $[-1.6311,\ -0.0595]$ & Yes \\
Broad & Equity & 5Y  & $-1.0588$ & 0.120 & $[-6.6553,\ +4.7896]$  & $[-2.8489,\ +0.8492]$ & No \\
Broad & Equity & 10Y & $-1.0279$ & 0.124 & $[-3.8292,\ +1.9550]$  & $[-2.2047,\ +0.3305]$ & No \\
Style & Bond   & 5Y  & $-1.0242$ & 0.218 & $[-4.8237,\ +3.2034]$  & $[-2.4798,\ +0.8595]$ & No \\
Style & Bond   & 10Y & $-0.9881$ & 0.195 & $[-3.4070,\ +1.7787]$  & $[-1.8963,\ +0.2680]$ & No \\
Style & Equity & 5Y  & $-1.0798$ & 0.283 & $[-10.6017,\ +8.9911]$ & $[-5.5885,\ +3.9790]$ & No \\
Style & Equity & 10Y & $-1.0395$ & 0.276 & $[-8.5805,\ +7.0025]$  & $[-3.7531,\ +2.2017]$ & No \\
\bottomrule
\end{tabular}
\end{table}

The check fails. One of the eight $[P_5,P_{95}]$ intervals lies strictly below zero: broad-index bond funds at ten years, $[-1.6311,\ -0.0595]$. The other seven contain zero, and with the full-range support all eight do, including the ten-year bond cell ($[-1.9302,\ +0.2518]$). The one-year cells, which are outside the eight, are wider still: $[-2.5626,\ +0.3715]$ for broad bond and $[-10.0723,\ +7.8817]$ for style equity. With the narrower 10th to 90th percentile support, four bond cells are negative (broad at five and ten years, $[-1.6163,\ -0.0837]$ and $[-1.4690,\ -0.2520]$; broad at one year; style at ten years) and no equity cell is.

The conclusion is that, without an assumption about the unlinked rows, the data do not sign the within-fund fee slope in seven of eight cells, and in no cell do they pin it near $-1$. The tight estimates of Table~\ref{tab:emp-fe} are informative only under the assumption that unlinked rows resemble linked ones. An intermediate assumption shows how much it buys: if each unlinked row's implied gross return may differ from its fund's linked classes by at most $0.25$ percentage points, the ten-year broad bond slope is bounded in $[-1.0545,\ -0.9104]$ and the five-year one in $[-1.0789,\ -0.9374]$. That restriction is plausible for classes of one portfolio, but it is an assumption, and it presumes the linked classes of the same fund are correctly benchmarked.

\subsection{Limits}

The fund panel is a cross-section of the latest filings. It has no time series of expense ratios, so five- and ten-year results assume the latest fee applied throughout. It has no dead funds, so levels of active return are subject to survivorship. Its horizons are nested, so it cannot measure persistence. Linkage coverage is below both targets and cannot reach them under a one-index rule. The pooled sample contains 1{,}977 broad rows with an unclassified mandate that enter the all-trust figures only.

\section{What the diagnostics show}
\label{sec:emp-interpretation}

Read together, the measurements support four descriptive statements and no causal one.

First, on both prediction venues binned reliability error is small: at most $0.0051$ in every cohort with more than 300 events. On Polymarket, across all markets, squared error is within 3.2\% of the level $q(1-q)$ that a calibrated price implies at both horizons (ratios $0.969$ and $1.017$). On Kalshi it is not: the ratio of the Brier score to $\overline{q(1-q)}$ is $0.631$ across all contracts and $0.940$ with one contract per event, and the look-ahead risk of the previous-price field, the uncontrolled horizons, and the 14{,}271 excluded short-lived contracts all qualify that comparison. This is a statement about average calibration in the sampled contracts. It is not evidence that any individual price equals a mean belief, and it does not bound profits net of realistic costs, since $D_M$ changes sign with the cost proxy on Kalshi.

Second, on a fixed set of Polymarket contracts mean squared error is 30.6\% lower one day before resolution than one week before. The fall is statistically clear on the matched panel and is driven by a minority of events. It is what the arrival of information over the final week would produce. The panel does not identify the cause, and it cannot separate information arrival from changes in who trades.

Third, the appearance of a square-root horizon law in order-book spreads is produced by Polymarket's tick rule. Spreads and price impact scale with the outcome standard deviation $\sqrt{p(1-p)}$, with a horizon elasticity near $0.05$ to $0.11$. These are cross-sectional regularities of quoted liquidity. No specification here tests a model of how liquidity is supplied.

Fourth, within a fund, disclosed fees come out of net returns close to one for one at five and ten years on the rows where the benchmark is unambiguous, and the result does not survive worst-case treatment of the remaining rows in seven of eight cells. Positive active returns of bond funds against the regulatory broad index disappear against style indices. Neither finding is a test of the theory's equilibrium predictions about fees or skill: the first is fee accounting within a portfolio, the second a property of benchmark choice.

Evidence that would bear on the theory causally is absent: laboratory or field markets in which fundamental variance, research cost, or capacity is varied by design; longitudinal order-book panels following the same contract to resolution; matched-horizon quotes on Kalshi; and a survivorship-free fund panel with time-varying fees and non-overlapping return windows.

\section{Reproducibility and data availability}
\label{sec:emp-repro}

All three data sets derive from public sources: the Kalshi public API, Polymarket's public market, price-history, and order-book endpoints, and SEC EDGAR. No proprietary or licensed data are used.

One empirical artifact is in the public repository: \texttt{verification/w99\_ncsr\_205\_merged.json}. It holds the linkage summary of Table~\ref{tab:emp-linkage}, the regression and bound results behind Tables~\ref{tab:emp-fe} and~\ref{tab:emp-manski} for every benchmark, mandate, and horizon, the summary gate-status record, the lists of rows that remain unlinked, and SHA-256 digests of the four upstream result files it was built from.

The following are absent from the public repository.
\begin{itemize}
\item Fund data: the retrieved N-CSR inline XBRL instance documents and their schema, presentation, and label linkbases; the retrieval manifest; the row-level panel of 11{,}688 share-class by horizon observations; and the four upstream result files whose digests the artifact records.
\item Fund pipelines: the XBRL and inline-table parsers, the benchmark linkage code, the fixed-effects regression code, and the linear programs that compute the worst-case bounds. The numbers in Table~\ref{tab:emp-active} and in the pooled fee regressions come from this pipeline's output, which is also absent.
\item Kalshi: the 139 hashed API responses, their manifest, and the filtering and analysis scripts behind Tables~\ref{tab:emp-kalshi} and~\ref{tab:emp-kalshi-cost}.
\item Polymarket: the market metadata for the 8{,}326 markets, the price-history responses, the 80 reference and 310 stratified order-book snapshots with their manifests, and the scripts behind Tables~\ref{tab:emp-poly} to~\ref{tab:emp-poly-depth}.
\end{itemize}

It follows that a reader of the public repository can inspect the aggregate fund results in the artifact but cannot regenerate them, and can neither inspect nor regenerate the prediction-market results. The fund filings can be retrieved again from EDGAR by trust identifier and filing period, although later amendments may alter them. The exchange data are snapshots of live services taken in December 2026: order books cannot be retrieved again as they were, and the availability of historical prices depends on the venues' endpoints. Until the raw snapshots and pipelines are deposited, every number in Sections~\ref{sec:emp-kalshi} to~\ref{sec:emp-ncsr} other than those in the artifact should be treated as reported by the authors and not independently reproducible.

\chapter[A pre-registered empirical test]{A pre-registered test of the disclosure and entry predictions}\label{ch:prereg}

\begingroup\sloppy
\providecommand{\tauM}{}\renewcommand{\tauM}{\tau_{M}}
\providecommand{\tauN}{}\renewcommand{\tauN}{\tau_{N}}
\noindent\emph{Analysis plan, version 1.2, dated 23 December 2026, not yet locked.}

\section*{Status of this protocol}

This is an analysis plan. It contains no empirical result. No market data were read in writing it, and every number in Section~\ref{pr:sec:power} comes from a Monte Carlo simulation whose data-generating process is a stated design assumption. The plan becomes binding when (i) the frozen treatment and stratum lists of Section~\ref{pr:sec:lock} are hashed and deposited and (ii) this protocol and the executable estimator and simulation code are deposited with their SHA-256 digests, both before any post-shock outcome is retrieved. The plan is not ready to be locked: Section~\ref{pr:sec:power} shows that arm~D as previously sized is underpowered, and it lists what has to be decided and recomputed first.

The two arms of the plan do not stand in the same relation to the theory. Section~\ref{pr:sec:theory} states, for each arm, which part of the operationalised prediction is a theorem of Chapter~\ref{sec:strategic} or of Appendix~\ref{app:delta_cs}, and which part is a bridge or proxy assumption that no theorem supplies. Any change to that correspondence made before lock is recorded with the deposit.

\section{The prediction under test}
\label{pr:sec:theory}

Chapter~\ref{ch:empirical} states that its data cannot test the theory causally, because nothing in them moves research cost, capacity, or fundamental variance exogenously. This plan specifies the test that would.

\paragraph{Operationalised prediction.} Let a shock $Z$ lower the rent an informed trader earns from private information, with the trader's entry cost unchanged. Two kinds of shock are considered.
\begin{itemize}
\item[(D)] \emph{Disclosure.} The precision of a public forecast of the payoff rises. This is the comparative static of Theorem~DR1(a). With a common entry cost and observed pure or sequential entry, profits are $\pi_n=b_n\sqrt s$ in the variance $s$ that the public report leaves, the entry count is a step function of $s$, and a fall of $s$ across a threshold $s_i$ removes the $i$th buyer and raises the loss by $s_i(f_{i-1}-f_i)$. Between thresholds the loss $s f_n$ falls with $s$. Theorem~DR6 bounds the size of the rise.
\item[(T)] \emph{Trading friction.} The minimum tick size rises, so that trading on a small informational edge costs more. A tick size is not a primitive of the model: the friction parameter of Law~III is the auction interval $\Delta$. The prediction of arm~T is derived below in three layers (a theorem, a bridge assumption, a proxy assumption), and only the first is proved.
\end{itemize}
In markets where informed entry was just profitable before the shock (the \emph{marginal stratum}, $M$), informed traders exit, and the pricing error \emph{rises}. In markets where entry was comfortably profitable or absent (the \emph{non-marginal stratum}, $N$), nobody exits, and under (D) the pricing error falls there.

\paragraph{Arm T: what is theorem and what is assumption.}
\emph{The theorem.} In $\Delta$ the theory has two entry margins of opposite sign. The rent of a sole insider, $\pi_1(\Delta)$, is strictly decreasing in $\Delta$, so a longer interval can remove the last insider and raise the error. The rent of each of two insiders, $\pi_2(\Delta)$, rises with $\Delta$ up to a peak at $\nu\Delta<\tfrac12$, so a longer interval can also bring in a second insider and lower the error (Theorem~DR5; Theorem~\ref{cs:thm:rent-shape}). Theorem~\ref{cs:thm:cs} classifies the sign of the change in the normalized error $V$ for every pair of intervals, and Theorem~\ref{cs:thm:ident} names a set of markets, defined from pre-shock population moments alone, on which duplication is excluded. The statement used here is Corollary~\ref{cs:cor:tick}. Let $V_0$ be the pre-shock normalized error, $n_0$ the pre-shock number of insiders and $D_0=\nu\Delta_0$, and let
\[
 \mathcal P=\bigl\{V_0\in[0.5226,\,1)\bigr\}\cup\bigl\{n_0=1\text{ and }D_0\ge D_2^{\max}=0.1875\bigr\}
\]
(constants rounded outward from Remark~\ref{cs:rem:constants}). Under observable pure or sequential entry at a common cost, every market in $\mathcal P$ has $\Delta V>0$ and a weakly lower number of insiders after any lengthening of the interval, whatever its size; after a proportional levy on trading profit it has $\Delta V\ge0$, with strict inequality exactly when an insider exits; and where the sole insider's rent falls below the entry cost, the error rises to its no-information level and participation falls under either change.

\emph{The bridge.} The theorem speaks of the interval and of a levy on profit, and the experiment changes a tick.
\begin{assumption}[tick bridge; not a theorem]\label{pr:ass:bridge}
In the markets of the marginal stratum, a wider binding tick acts as a lengthening of the effective clearing interval with the other primitives unchanged (Assumption~\ref{cs:ass:clock}), or as a proportional levy on informed trading profit at an unchanged interval (Assumption~\ref{cs:ass:tax}), or as both together.
\end{assumption}
No result of this monograph derives Assumption~\ref{pr:ass:bridge} from a model with a discrete price grid; that model is an open problem (Section~\ref{cs:sec:open}). A cost proportional to the size of the order, of the kind studied for a one-shot economy in Section~\ref{sec:law3-boundary}, is a third possibility that the assumption excludes: it can deter trade on small price gaps, and so raise the error, even when nobody exits.

\emph{The proxy.} The set $\mathcal P$ is defined by population moments of the model, and the frozen stratum of Section~\ref{pr:sec:lock} is defined by spread and volume.
\begin{assumption}[stratum proxy; not a theorem]\label{pr:ass:proxy}
The stocks of the marginal stratum $M$ of arm~T lie in $\mathcal P$: one informed trader is active before the pilot, and a slower clock does not attract a second.
\end{assumption}
Assumption~\ref{pr:ass:proxy} can fail in both directions that Appendix~\ref{app:delta_cs} describes (Section~\ref{cs:sec:armT}). A low-volume stock may have no informed trader, and then nothing changes. In a liquid universe even the lowest volume third may be thick enough for a second insider, and then under the clock bridge the error falls (Theorem~\ref{cs:thm:cs}(2c)).

\emph{The prediction.} Under Assumptions~\ref{pr:ass:bridge} and~\ref{pr:ass:proxy} and the maintained hypotheses of the model, Corollary~\ref{cs:cor:tick} gives $\tauM\ge0$ in units of the model's error $V$, with $\tauM>0$ under the clock bridge or whenever an insider exits. This is the first leg of H1 in arm~T. The second leg of H1, $\tauM-\tau_{N,\mathrm{bind}}>0$, compares $M$ with the high-volume stocks on which the tick also binds. It is implied under the levy alone if no insider exits in $N_{\mathrm{bind}}$, and under the clock bridge if $N_{\mathrm{bind}}$ consists of inactive markets and of sole-insider markets that a second insider enters (Theorem~\ref{cs:thm:filter}(2a,2d)). It is not implied in general: in active markets whose count does not change, a longer interval raises the error as well (Lemma~\ref{cs:lem:fn-mono}(2)). The second leg is kept as a guard against effects of a binding tick that lie outside the model, and it is a restriction beyond the theorem.

A direct change of the clearing interval (a batch-auction frequency, a delay imposed on all orders) would need no bridge, and Section~\ref{cs:sec:armT} gives the two-stratum design for it, with predictions of opposite sign on the exit and duplication strata. No such experiment is part of this plan. A latency shock is not part of arm~T either, because its sign depends on the direction and on the margin: in the fast-trading regime a shorter interval lowers $\pi_2(\Delta)$ and can remove the second insider, which raises the error, whereas a longer interval can bring a second insider in and lowers it.

\paragraph{Scope of the theoretical prediction.} Theorem~DR1 concerns observed pure or sequential entry with a common cost. Under independent mixed entry the discrete jump is absent (Theorems~DR3 and~DR4), although with two buyers and fast trading the loss still rises as the report improves just below the threshold $s_2$ (Theorem~DR3(d)). The loss of the theory is the lifetime-weighted squared error of the last public price before the announcement, whereas the plan measures squared error at a fixed horizon before resolution. The marginal stratum of Section~\ref{pr:sec:lock} is an observable proxy for markets whose remaining variance lies just above an entry threshold. A \textsc{Refuted} verdict in arm~D therefore rejects the conjunction of the entry institution of Theorem~DR1, the horizon measure, and the stratum proxy. It does not by itself say which of the three failed.

In arm~T the outcome is the squared normalised announcement return at a fixed lead time. Lemma~\ref{cs:lem:fn-mono}(1) equates the fixed-lead-time error with the lifetime-weighted error when the announcement time is exponential and independent of trading. Earnings dates are known in advance, so that identity is not available and the horizon measure is a further link. A \textsc{Refuted} verdict in arm~T rejects the conjunction of the model's maintained hypotheses (Gaussian one-lot economy, observable pure or sequential entry, common cost), Assumption~\ref{pr:ass:bridge}, Assumption~\ref{pr:ass:proxy} and the horizon measure. It does not refute Corollary~\ref{cs:cor:tick}, which is a mathematical statement.

\paragraph{Why the sign is diagnostic.} In a benchmark with a fixed set of informed traders, a more precise public forecast weakly lowers pricing error in every market. The prediction above has the opposite sign in a set of markets named in advance. A rise in error that appears everywhere, or in markets not named in advance, does not count as support.

\section{Hypothesis}
\label{pr:sec:hyp}

Let $L_i=\bigl((y_i-q_i)/s_i\bigr)^2$ be the loss of observation $i$, let $E_i$ be the primary measure of pricing error built on it (Section~\ref{pr:sec:outcome}: $E=L$ in arm~T, the calibrated-price component of $L$ in arm~D), and let $\tauM$ be the difference-in-differences effect of the shock on mean pricing error in the marginal stratum:
\begin{equation}
\begin{aligned}
\tauM \;=\;& \bigl(\mathrm{E}[E\mid M,\text{treated},\text{post}]-\mathrm{E}[E\mid M,\text{treated},\text{pre}]\bigr)\\
 &-\bigl(\mathrm{E}[E\mid M,\text{control},\text{post}]-\mathrm{E}[E\mid M,\text{control},\text{pre}]\bigr).
\end{aligned}
\label{pr:eq:tauM}
\end{equation}
\begin{description}
\item[H1 (confirmatory, one per arm).] $\tauM>0$ in arm~D; $\tauM>0$ and $\tauM-\tau_{N,\mathrm{bind}}>0$ jointly in arm~T, where $\tau_{N,\mathrm{bind}}$ is the same contrast in the high-volume stocks on which the tick binds (Section~\ref{pr:sec:lock}).
\item[H0.] $\tauM\le 0$ in arm~D (the benchmark with no exit implies $\tauM<0$); $\tauM\le 0$ or $\tauM\le\tau_{N,\mathrm{bind}}$ in arm~T (since a fixed set of traders can show $\tauM>0$ through the spread alone).
\end{description}
The confirmatory family has two members, H1 in arm~D (one-sided $p$-value $p_{+,D}=p_+(\hat\tau_M)$) and H1 in arm~T (intersection-union one-sided $p$-value $p_{+,T}=\max\{p_+(\hat\tau_M),\,p_+(\hat\tau_M-\hat\tau_{N,\mathrm{bind}})\}$). Each is tested at $\alpha=0.025$, and the Holm procedure is applied across $(p_{+,D},p_{+,T})$ when both arms are run ($0.0125$ for the smaller $p$-value, then $0.025$). A single-arm study uses $0.025$. The power figures in Section~\ref{pr:sec:power} are for $\alpha=0.025$.

Secondary, directional, not part of the confirmatory family: (S1) participation falls in $M$ (exit); (S2) localisation, $\tauM-\tauN>0$ in arm~D; (S3) in arm~D the price's advantage over the public forecast, $(y-f)^2-(y-q)^2$, falls in $M$; (S4) the quoted half-spread rises in $M$.

\section{Identification}
\label{pr:sec:ident}

\subsection{Design}

Both arms use the same design: a dated shock that reaches a treated set of markets and not a control set, a stratum variable fixed before the shock, and a saturated two-by-two-by-two comparison (treated, post, marginal). The identifying assumption is parallel trends in mean loss between treated and control markets \emph{within the marginal stratum}. Level differences between treated and control markets, between strata, and common changes over time are all absorbed.

\subsection{Arm T: the primary candidate}

\emph{The U.S.\ SEC Tick Size Pilot} (October 2016 to September 2018). The pilot widened the quoting increment from \$0.01 to \$0.05 for three test groups of roughly 400 small-capitalisation stocks each, with roughly 1{,}200 stocks as controls, and assignment was by stratified random sampling. Randomisation makes parallel trends hold in expectation by design, which no other candidate below offers. The resolution events are quarterly earnings announcements: $q$ is the benchmark-adjusted log closing mid-quote two trading days before the announcement, $y$ the benchmark-adjusted log closing mid-quote one trading day after (mid-quotes keep bid--ask bounce from the wider spread out of the loss, \citealp{thomaszhangzhu2022}), and $s$ the stock's pre-pilot daily return volatility scaled to the three-day window. The loss is the squared normalised announcement return, a measure of how much of the announcement was \emph{not} in the price beforehand. Pre period: the eight announcements before October 2016. Post period: announcements during the pilot. The pilot's end in 2018 is a pre-specified replication with the sign reversed ($\tauM<0$ when the tick narrows again); it is reported separately and is not pooled.

The group counts, dates, and eligibility rules quoted here (and whether \texttt{treated} pools all three test groups or restricts to the two quote-and-trade test groups) are approximate and must be fixed against the SEC order and the FINRA pilot lists before lock. The pilot is historical, and its effects on liquidity and on price discovery around earnings announcements have been studied in published work. Registration of this arm therefore protects against flexibility in the stratum, the outcome, and the estimator; it does not protect against prior knowledge of the pilot's aggregate effects, and the analyst records before lock which published pilot results were known. In particular, \citet{leewatts2021} report that around quarterly earnings announcements the wider tick slowed algorithmic trading, raised information acquisition before the announcement and improved price discovery ahead of it. That aggregate result has the sign opposite to H1. It is the sign that Theorem~\ref{cs:thm:cs}(2c) gives under the clock bridge for sole-insider markets with room for a second insider (the duplication margin of Theorem~DR5), and that the back-running mechanism of \citet{yangzhu2020} would produce; arm~T asks only whether the pre-named marginal stratum behaves differently. Related evidence on the pilot is in \citet{chungleerosch2020}, \citet{albuquerquesongyao2020} and \citet{wernerrindibutiwen2023}. Data: TAQ or equivalent quotes, CRSP or equivalent daily prices, announcement dates. These are licensed sources, unlike the public sources of Chapter~\ref{ch:empirical}.

\subsection{Arm D: candidates in decreasing order of credibility}

Arm~D uses binary event contracts, where the payoff $y\in\{0,1\}$ is observed exactly and no asset-pricing model is needed. It requires a dated, exogenous improvement in a public forecast $f$ that is observable contract by contract.
\begin{enumerate}
\item \emph{Weather contracts and upgrades of public numerical guidance.} Daily temperature contracts settle on an official observation, and the public forecast is archived. Operational upgrades of national weather guidance are scheduled by the forecasting agency without reference to the venue. Treated and control are station-by-lead-time cells with large and negligible verified skill gains from the upgrade, determined from the agency's own pre-implementation evaluation. No upgrade date is asserted here; the dates and the skill gains must be taken from the agency's service change notices before lock.
\item \emph{Venue-level changes in a forecast displayed on the venue}, where the change is dated, applies to some contract series and not others, and improves public precision about payoff variation that a trader could also have learned privately. The treated and control series must be those the venue's dated notice names.
\item \emph{Scheduled macroeconomic releases and public nowcasts} (a new or re-specified public nowcast of an inflation or output release). Exogenous to the venue, but with roughly a dozen events per series per year the event count is far below the requirement in Table~\ref{pr:tab:power}. This candidate is admissible only pooled across series and years, and only where a benchmark forecast $f$ that was archived in the pre period is superseded on the shock date; a forecast reconstructed after the fact does not qualify.
\end{enumerate}
Not admissible for confirmatory use: clarifications of contract resolution rules (they remove payoff uncertainty that no trader could learn, which leaves the insider's rent unchanged, lowers error without exit and comes with no numerical forecast $f$); re-displays of a forecast that was already public elsewhere; firm decisions to start or stop earnings guidance (chosen by the firm, so not exogenous); and Polymarket's rule that switches a market's tick from $0.01$ to $0.001$ once its price enters the tails below $0.04$ or above $0.96$ (Chapter~\ref{ch:empirical}), because the running variable is the price itself and the outcome is a function of it. The latter may be reported as exploratory.

Chapter~\ref{ch:empirical} records two defects that disqualify the existing prediction-market panels for this test: Kalshi prices that are a last-traded field with unknown timing, and the absence of quotes at matched horizons. Arm~D therefore requires quotes sampled at a fixed horizon $h$ before resolution ($h=24$ hours, primary), collected prospectively or from a time-stamped archive.

\subsection{The marginal stratum}
\label{pr:sec:lock}

The margin is the theory's own object, a market whose informed rent lies just above the entry cost, and the test is only as sharp as the observable proxy for it. The stratum is defined from pre-shock data only, at the level of the family (contract series in arm~D, stock in arm~T), and frozen:
\begin{itemize}
\item Arm D: families in which the price beat the public forecast in the pre period, $\bar V=\overline{(y-f)^2-(y-q)^2}>0$, and which lie in the bottom third of pre-period dollar volume among such families. Informed traders are present and their rent is thin.
\item Arm T: stocks whose pre-pilot time-weighted quoted spread was below \$0.05 (the new tick binds) and which lie in the bottom third of pre-pilot dollar volume among such stocks.
\end{itemize}
All other eligible families form stratum $N$. In arm~T the subset $N_{\mathrm{bind}}$ of $N$ collects the stocks with a pre-pilot spread below \$0.05 in the upper two thirds of dollar volume: the new tick binds there, but entry is not expected to be marginal. The lists of treated families, marginal families, and (in arm~T) $N_{\mathrm{bind}}$ families and pre-pilot price levels $P_{i,\mathrm{pre}}$ are written to a file whose SHA-256 digest is deposited before any post-shock outcome is retrieved. After lock, the argument that a market ``was not really marginal'' is not available as a defence of the theory.

The arm-T stratum is a proxy for the set $\mathcal P$ of Section~\ref{pr:sec:theory} (Assumption~\ref{pr:ass:proxy}). To make the quality of the proxy visible, the analyst reports before lock, from pre-pilot rows only and for each stratum, the distribution across stocks of an empirical counterpart of $V_0$: the ratio of the mean squared normalised announcement return to the mean squared normalised return over the whole interval between two announcements, announcement window included. The share of $M$ with a ratio in $[0.5226,1)$ is reported. This figure is descriptive. It is not a design check and does not enter the decision rule, because the identification of the denominator with the prior variance $\Sigma_0$ of the model is itself an assumption.

\subsection{Threats and how each is handled}

\begin{itemize}
\item \emph{Differential trends.} Check G0b (placebo) below. A failed placebo voids the test; it does not count for or against the theory.
\item \emph{The shock did not bite.} Check G0a (first stage).
\item \emph{Composition.} In arm~D each contract resolves once, so the design is a repeated cross-section of events. Families are fixed, and the leave-one-family-out range of $\hat\tau_M$ is reported, so that a result carried by one family's changing weight is visible.
\item \emph{Mechanical tick effects on measured error.} Both prices of the arm-T loss are subject to the tick. In dollar units, rounding errors that are uniform on the tick, uncorrelated with each other and with the pricing error add $2\times\text{tick}^2/12=\text{tick}^2/6$ to mean squared error, uncorrelated errors bounded by $\pm\text{tick}/2$ add at most $2\times(\text{tick}/2)^2=\text{tick}^2/2$ (the sensitivity figure), and the squared rounding error of the difference never exceeds $\text{tick}^2$. Converting dollar ticks to normalized log-price loss units via the frozen pre-pilot share price $P_{i,\mathrm{pre}}$ and volatility scale $s_i$ gives $\Delta R_{\mathrm{unif}}=((\text{tick}_{\mathrm{post}}^2-\text{tick}_{\mathrm{pre}}^2)/6)\,\overline{(P_{i,\mathrm{pre}}s_i)^{-2}}_{i\in M}$ and $\Delta R_{\mathrm{sens}}=((\text{tick}_{\mathrm{post}}^2-\text{tick}_{\mathrm{pre}}^2)/2)\,\overline{(P_{i,\mathrm{pre}}s_i)^{-2}}_{i\in M}$. In arm~T the analyst computes both figures from the frozen pre-period data and reports them next to $\hat\tau_M$; an estimate inside $\Delta R_{\mathrm{sens}}$ is not counted as support.
\item \emph{Look-ahead.} Rows whose quote time is not strictly before resolution are rejected by the pipeline.
\end{itemize}

\section{Outcome, estimators, and data}
\label{pr:sec:outcome}

\subsection{Primary outcome}

\emph{Arm T.} $E_i=L_i=\bigl((y_i-q_i)/s_i\bigr)^2$, capped at $25$ (a five-standard-deviation announcement return). The cap is fixed here and not tuned.

\emph{Arm D.} With $s_i=1$, $L_i$ is the squared error whose cohort mean is the Brier score of Chapter~\ref{ch:empirical}. That chapter's identity $(y-q)^2=q(1-q)+(y-q)(1-2q)$ splits it into the error a calibrated price carries and a remainder with mean zero under calibration. The primary outcome is the first term,
\[
E_i \;=\; S_i \;=\; q_i(1-q_i).
\]
The reason is power, and it was found by simulation, not assumed. $L$ carries the Bernoulli noise of the payoff; $S$ does not. In the simulations of Section~\ref{pr:sec:power} the standard deviation of the estimate based on $S$ is $0.35$ to $0.41$ of that based on $L$, and the test on $L$ does not reach 80\% power at 25{,}600 events for any exit share. The price paid is an assumption: $S$ measures pricing error only if the remainder has no differential change, that is, if the shock does not change calibration differently in treated marginal markets. Two safeguards are therefore part of the rule in Section~\ref{pr:sec:gates}: a calibration check (G0d), and a requirement that the model-free estimate on $L$ point the same way. The estimate on $L$ is always reported next to the primary one.

\subsection{Primary estimator}

$\hat\tau_M$ is the sample analogue of~\eqref{pr:eq:tauM}: ordinary least squares of $E_i$ on eight cell indicators, with the contrast of the four marginal-stratum cell means. No covariates enter the primary specification. Standard errors are Liang--Zeger CR1, clustered by event in arm~D and by stock in arm~T, with $G/(G-1)$ scaling as in Chapter~\ref{ch:empirical}. The reference distribution is Student's $t$ with degrees of freedom equal to the number of clusters contributing to the contrast minus four.

\subsection{Other estimators}

All use the same saturated regression and clustering. First stage: the treated-post-share-weighted average over strata of the difference-in-differences in the sharpness of the public forecast, $f(1-f)$ (arm~D, predicted negative), or in quoted half-spread (arm~T, predicted positive). In arm~D the same contrast in the model-free public-forecast loss $(y-f)^2$ is reported beside it; it is too noisy to serve as the check (in the first simulation of this plan it passed in 10 to 23\% of runs at 800 to 1{,}600 events with a real shock), and the check on $f(1-f)$ presumes the public forecast is calibrated, which is to be shown from the forecaster's own verification record before lock. Exit: the marginal-stratum contrast in log participation. Descriptives per cell follow Chapter~\ref{ch:empirical}: mean loss, $\overline{q(1-q)}$, public-forecast loss, the cost-adjusted margin $D_M=\overline{L-2c}$ with $c=\max(0.0005,\text{half-spread})$, CR1 standard error, and design effect. Robustness, reported whatever the outcome: one observation per cluster and cell; the leave-one-family-out range and number of sign changes; and the whole pipeline re-run on files sampled at horizons of 6 and 168 hours.

\subsection{Data schema}

One row per contract (arm~D) or per stock-announcement (arm~T) at the pre-registered horizon. CSV or Parquet. The pipeline refuses a file that violates any rule and lists every violation; it drops no row silently.

\begin{center}
\small
\begin{tabular}{llp{9.2cm}}
\toprule
Column & Type & Definition and rule \\
\midrule
\texttt{contract\_id} & string & Unique row key. \\
\texttt{cluster\_id} & string & Inference cluster: event (D), stock (T). In arm~D an event lies in one design cell. \\
\texttt{family\_id} & string & Unit on which \texttt{treated} and \texttt{marginal} are frozen. \\
\texttt{treated} & 0/1 & Exposed to the shock. Constant within family. \\
\texttt{post} & 0/1 & Resolves after the shock date. \\
\texttt{marginal} & 0/1 & Member of the frozen marginal stratum. Constant within family. \\
\texttt{n\_bind} & 0/1 & Arm T, required. Member of the frozen binding non-marginal stratum $N_{\mathrm{bind}}$. Constant within family. \\
\texttt{pre\_price} & float & Arm T, required. Frozen pre-pilot share price $P_{i,\mathrm{pre}}>0$ (dollars). \\
\texttt{rel\_period} & integer & Event-time bin; negative before the shock. \texttt{post} must equal \texttt{rel\_period}$\,\ge 0$. \\
\texttt{y} & float & Resolved value: payoff in $\{0,1\}$ (D); adjusted log price after the announcement (T). \\
\texttt{q} & float & Price at horizon $h$: mid quote in $[0,1]$ (D); adjusted log price (T). \\
\texttt{participation} & float & Log count of distinct accounts trading in the window $[T-h-7\text{d},\,T-h]$ (D); log count of institutional-size trades in the same window, or the nearest available proxy fixed at lock (T). \\
\texttt{f} & float & Arm D, required. Public forecast probability in $[0,1]$, time-stamped no later than the quote. \\
\texttt{half\_spread} & float & Arm T, required; arm D, optional. Quoted half-spread at the quote time, $\ge 0$. \\
\texttt{scale} & float & Arm T, required. Pre-period volatility $s_i>0$. \\
\texttt{horizon\_hours} & float & Optional. Must be constant within a run. \\
\texttt{snapshot\_ts}, \texttt{resolve\_ts} & ISO time & Optional. Quote time must be strictly before resolution. \\
\texttt{volume\_usd} & float & Optional, descriptive. \\
\bottomrule
\end{tabular}
\end{center}

\section{Decision rule and design checks}
\label{pr:sec:gates}

Let $\bar E_0$ be the mean of the primary outcome in the marginal, control, pre-period cell. The smallest effect of interest is $\delta=0.10\,\bar E_0$: a rise in error below one tenth of its baseline level is treated as no reversal. Let $U$ be the upper end of the two-sided 95\% confidence interval for $\tauM$ and $p_+$ the one-sided $p$-value for $\tauM>0$.

\paragraph{Design checks.} All must pass, or the verdict is \textsc{Uninformative}: the study neither supports nor refutes the theory.
\begin{description}
\item[G0a] The first-stage estimate has the predicted sign with one-sided $p<0.025$.
\item[G0b] The placebo estimate of $\tauM$ on pre-period rows, with a fictitious shock at the midpoint of the pre period, has two-sided $p\ge 0.05$.
\item[G0c] Each of the four marginal-stratum cells contains at least 30 clusters.
\item[G0d] Arm D only. The marginal-stratum difference-in-differences of the remainder $L-S$ has two-sided $p\ge 0.05$.
\end{description}
G0b and G0d are tests that must \emph{not} reject, so each fails by chance in about 5\% of valid designs, and neither can establish that its assumption holds. Section~\ref{pr:sec:power} measures how little G0b detects.

\paragraph{Verdicts, given that the design checks pass.}
\begin{description}
\item[\normalfont\textsc{Confirmed}] The confirmatory $p$-value ($p_{+,D}$ in arm~D, $p_{+,T}=\max\{p_+(\hat\tau_M),\,p_+(\hat\tau_M-\hat\tau_{N,\mathrm{bind}})\}$ in arm~T) is below $0.025$ (Holm-adjusted across $(p_{+,D},p_{+,T})$ when both arms are run), in arm~D the model-free estimate on $L$ is positive, and in arm~T $\hat\tau_M>\Delta R_{\mathrm{sens}}$.
\item[\normalfont\textsc{Refuted}] In arm~D, $U<\delta$ and the model-free estimate on $L$ is below one tenth of the baseline mean of $L$; in arm~T, $\min\{U,\,U_{\mathrm{diff}}\}<\delta$, where $U_{\mathrm{diff}}$ is the upper end of the two-sided 95\% confidence interval for $\tauM-\tau_{N,\mathrm{bind}}$. The data exclude a rise in error (or, in arm~T, an excess rise over $N_{\mathrm{bind}}$) of even one tenth of baseline in the markets the theory named. The pipeline labels the refutation by the link that failed:
  \begin{description}
  \item[R-A] participation fell (one-sided $p<0.025$) and error did not rise: exit occurred and the reversal did not follow;
  \item[R-B] the lower confidence bound on the participation effect is above $-0.10$ log points: no exit occurred in the stratum where the theory places the margin;
  \item[R-C] error did not rise and the participation estimate is too imprecise to say which link failed.
  \end{description}
\item[\normalfont\textsc{Inconclusive}] neither of the above, including the case in which the primary and the model-free estimates disagree.
\end{description}
The rule is applied in that order. An interval that excludes zero from below and also lies under $\delta$ (a rise in error that is statistically clear and smaller than one tenth of baseline) is \textsc{Confirmed}, and the report states that the effect is below $\delta$.

\paragraph{What refutes the theory, stated without the notation.} If the shock demonstrably happened, the pre-period shows no differential trend, and the 95\% interval for the change in pricing error in the pre-named marginal markets lies entirely below one tenth of the baseline error, then the sign prediction is false in that setting. Under arm~D this includes the most likely outcome under the standard benchmark: error falls in the marginal stratum as it does elsewhere. A \textsc{Refuted} verdict in an arm with a randomised shock (arm~T) is not rescued by a \textsc{Confirmed} verdict in an observational arm. What each verdict bears on follows Section~\ref{pr:sec:theory}: a verdict in arm~D bears on Theorem~DR1 jointly with the entry institution and the stratum proxy, and a verdict in arm~T bears on Corollary~\ref{cs:cor:tick} jointly with the bridge and proxy assumptions (Assumptions~\ref{pr:ass:bridge} and~\ref{pr:ass:proxy}), neither of which is a theorem.

\paragraph{What does not count as support.} A positive $\hat\tau_M$ with $p_+\ge 0.025$; a positive effect in stratum $N$ or in a stratum defined after lock; a positive effect on spreads or on $D_M$ without one on the primary outcome; any result from a run in which a design check failed; in arm~T, an estimate within the mechanical sensitivity figure, or one not exceeding $\hat\tau_{N,\mathrm{bind}}$.

\section{Power and minimum detectable effect}
\label{pr:sec:power}

A Monte Carlo simulation of both arms applies the estimator and decision rule above unchanged (seed 20261223). The arm-D cells were recomputed for this version of the plan with 2{,}000 replications per power cell and 4{,}000 per null cell, at six sample sizes from 800 to 25{,}600 events. The arm-T cells were recomputed with the comparison leg (4{,}000 replications per power cell and 20{,}000 per null cell) and are reported in Section~\ref{pr:sec:open-v12}. All figures below come from the simulation and describe the design, not any market.

\paragraph{Arm D generator.} An event has a latent outcome $x=u_{\text{pub}}+u_{\text{priv}}+u_{\text{res}}$ with variance shares $0.50$, $0.25$, $0.25$, and a ladder of contracts paying $1\{x>k_j\}$ (mean 8 contracts per event). The public forecast is $f=\Pr(y=1\mid u_{\text{pub}})$. With a sole informed trader present the price is $\Pr(y=1\mid u_{\text{pub}},m)$, where $m$ is a signal that leaves a share $f_1=\tfrac13$ of the variance of $u_{\text{priv}}$ unrevealed; without informed traders it is $f$. Both are calibrated, in line with the small reliability error that Chapter~\ref{ch:empirical} reports for Polymarket. The shock moves $0.05$ of variance from each of $u_{\text{priv}}$ and $u_{\text{res}}$ into $u_{\text{pub}}$. Under the theory, informed traders leave a share $\pi$ of marginal treated post-shock events; $\pi=0$ is the standard benchmark. Half the events are treated, half are post-shock, one third are marginal. Prices carry noise of $0.01$ and are rounded to a $0.01$ tick. The generated baseline Brier score, $0.080$, is of the order of the Polymarket Brier scores in Chapter~\ref{ch:empirical} ($0.05$ to $0.12$), which is the only use made of those numbers. The baseline mean of the primary outcome $S$ is $0.0825$, so the smallest effect of interest of Section~\ref{pr:sec:gates} is $\delta\approx0.0083$.

\paragraph{How the bound of Theorem~DR6 enters.} In the first version of this plan the simulated price revealed all of $u_{\text{priv}}$ when informed traders were present and none of it otherwise. No single entry threshold produces that jump: a sole insider leaves at least one third of the learnable variance unrevealed, and Theorem~DR6 caps the rise in error at exit at two thirds of it. The generator now enforces the cap at its most favourable value, $1-f_1=\tfrac23$. With the generator of the first version the reversal existed above an exit share of $0.28$ and reached $\tau_M=+0.0220$ at full exit. Under the cap the break-even exit share is $0.52$ and the effect at full exit is $\tau_M=+0.0092$ (closed form, before quote noise and rounding), so the earlier arm-D figures were optimistic by a factor of more than two in the effect. Four qualifications apply to the new figures.
\begin{enumerate}
\item The share $f_1=\tfrac13$ is the infimum of the sole insider's lifetime-weighted residual variance and is approached only in the fast-trading limit. The figures are therefore an upper bound on power for this shock. At $f_1=\tfrac12$ the break-even exit share is $0.76$ (Table~\ref{pr:tab:sens}).
\item Theorem~DR6 bounds a lifetime-weighted loss. Applying its bound to a price sampled at a fixed horizon is an assumption of the generator.
\item The shock is that of the first version (public variance gains $0.05$ from the private and $0.05$ from the residual component). A shock that moves only learnable variance gives different numbers (Table~\ref{pr:tab:sens}); which shock describes a candidate setting has to be settled before lock.
\item The generator is not calibrated to any real setting.
\end{enumerate}

\paragraph{Arm T generator.} Announcement returns are Student-$t_5$ with stock-specific volatility, a persistent stock-level variance multiplier (log standard deviation $0.4$), and a $10\%$ error in the volatility scale. Eight pre and seven post announcements per stock, half the stocks treated, one third marginal. Under the theory, announcement variance in marginal treated stocks rises by a proportion $\kappa$. The recomputation of Section~\ref{pr:sec:open-v12} covers both legs of H1, with every simulated stock binding.

\begin{table}[!htbp]
\centering
\caption{Simulated minimum detectable effect of the primary test, one-sided $\alpha=0.025$. In arm~D a sole insider leaves one third of the private variance unrevealed, the most favourable value Theorem~DR6 admits. $\tau(0)$ is the effect under the no-exit benchmark; the break-even is the exit share at which $\tau_M$ changes sign. MDE columns give the smallest effect index ($\pi$) reaching the stated power and the corresponding $\tau_M$; ``ach.'' is the power in fresh replications at that value. Power refers to the primary test, not to the \textsc{Confirmed} verdict. Arm~T is in Table~\ref{pr:tab:power-armT}. Simulated design figures, not empirical results.}
\label{pr:tab:power}
\footnotesize
\setlength{\tabcolsep}{2.4pt}
\begin{tabular}{llrrrrrrrr}
\toprule
 & & & & \multicolumn{3}{c}{80\% power} & \multicolumn{3}{c}{90\% power} \\
\cmidrule(lr){5-7}\cmidrule(lr){8-10}
Arm, outcome & Clusters & $\tau(0)$ & Break-even & MDE & $\tau_M$ & ach. & MDE & $\tau_M$ & ach. \\
\midrule
D, $S$ (primary) & 800 events & $-0.0100$ & 0.527 & \multicolumn{3}{c}{not reached} & \multicolumn{3}{c}{not reached} \\
D, $S$ (primary) & 1{,}600 events & $-0.0096$ & 0.520 & \multicolumn{3}{c}{not reached} & \multicolumn{3}{c}{not reached} \\
D, $S$ (primary) & 3{,}200 events & $-0.0096$ & 0.521 & \multicolumn{3}{c}{not reached} & \multicolumn{3}{c}{not reached} \\
D, $S$ (primary) & 6{,}400 events & $-0.0097$ & 0.523 & \multicolumn{3}{c}{not reached} & \multicolumn{3}{c}{not reached} \\
D, $S$ (primary) & 12{,}800 events & $-0.0096$ & 0.521 & 0.878 & $+0.0066$ & 0.798 & 0.945 & $+0.0078$ & 0.913 \\
D, $S$ (primary) & 25{,}600 events & $-0.0096$ & 0.522 & 0.777 & $+0.0047$ & 0.791 & 0.818 & $+0.0055$ & 0.906 \\
D, $L$ (model-free) & 800 to 25{,}600 ev. & $-0.0103$ to $-0.0098$ & 0.51 to 0.53 & \multicolumn{3}{c}{not reached} & \multicolumn{3}{c}{not reached} \\
\bottomrule
\end{tabular}
\end{table}

\begin{table}[!htbp]
\centering
\caption{Simulated error rates. ``Primary rejects'' is the rejection rate of the one-sided test of $\tau_M>0$; the last two columns are verdict frequencies under the full decision rule. Entries separated by slashes are for 800, 1{,}600, 3{,}200 (first line) and 6{,}400, 12{,}800, 25{,}600 (second line) events in arm~D (4{,}000 replications); arm~T is in Table~\ref{pr:tab:fpr-armT}. D-$L$ is arm~D run with the model-free outcome as primary. At the boundary null the exit share equals the break-even, so the shock bites and $\tau_M=0$.}
\label{pr:tab:fpr}
\footnotesize
\setlength{\tabcolsep}{4pt}
\begin{tabular}{>{\raggedright\arraybackslash}p{4.4cm}l>{\raggedright\arraybackslash}p{2.5cm}>{\raggedright\arraybackslash}p{2.5cm}>{\raggedright\arraybackslash}p{2.5cm}}
\toprule
Scenario & Arm & Primary rejects & \textsc{Confirmed} & \textsc{Refuted} \\
\midrule
Sharp null (nothing changes) & D-$S$ & .029/.019/.026/ .029/.022/.030 & .000/.000/.000/ .000/.000/.000 & .010/.014/.015/ .022/.017/.021 \\
Sharp null & D-$L$ & .028/.028/.026/ .022/.024/.025 & .000/.000/.000/ .000/.001/.001 & .002/.004/.004/ .005/.011/.015 \\
Boundary null & D-$S$ & .029/.025/.026/ .025/.025/.023 & .005/.009/.018/ .019/.019/.018 & .096/.178/.328/ .565/.807/.870 \\
Boundary null & D-$L$ & .026/.028/.025/ .025/.025/.025 & .011/.022/.022/ .024/.024/.024 & .035/.065/.091/ .140/.245/.449 \\
Sharp null, common post-period noise & D-$S$ & .017/.018/.015/ .010/.006/.003 & .000/.000/.000/ .000/.000/.000 & .011/.013/.016/ .022/.024/.023 \\
No-exit benchmark, shock bites & D-$S$ & .002/.000/.000/ .000/.000/.000 & .001/.000/.000/ .000/.000/.000 & .315/.600/.835/ .901/.901/.907 \\
Exit, private information worthless & D-$S$ & .000/.001/.000/ .000/.000/.000 & .000/.000/.000/ .000/.000/.000 & .373/.691/.863/ .906/.895/.901 \\
Trend violation (design failure) & D-$S$ & .059/.089/.128/ .193/.352/.584 & .015/.049/.084/ .118/.156/.114 & .053/.081/.116/ .180/.230/.085 \\
Trend violation (design failure) & D-$L$ & .053/.051/.070/ .103/.166/.280 & .024/.041/.065/ .097/.151/.254 & .026/.028/.035/ .039/.046/.070 \\
\bottomrule
\end{tabular}
\end{table}

\begin{table}[!htbp]
\centering
\caption{Arm~D, primary outcome $S$, generator under the bound of Theorem~DR6: frequency with which the primary test rejects and with which the full decision rule returns \textsc{Confirmed} and \textsc{Refuted}, by exit share $\pi$ and number of events (2{,}000 replications per cell). $\tau_M$ is the closed-form effect. The smallest effect of interest is $\delta\approx0.0083$.}
\label{pr:tab:verdict}
\small
\begin{tabular}{llrrrrrr}
\toprule
$\pi$ ($\tau_M$) & Rate of & 800 & 1{,}600 & 3{,}200 & 6{,}400 & 12{,}800 & 25{,}600 \\
\midrule
0.6 ($+0.0015$) & test rejects & 0.036 & 0.043 & 0.048 & 0.072 & 0.094 & 0.134 \\
 & \textsc{Confirmed} & 0.004 & 0.021 & 0.034 & 0.053 & 0.074 & 0.105 \\
 & \textsc{Refuted} & 0.073 & 0.134 & 0.253 & 0.418 & 0.676 & 0.760 \\
0.8 ($+0.0053$) & test rejects & 0.096 & 0.122 & 0.196 & 0.341 & 0.591 & 0.868 \\
 & \textsc{Confirmed} & 0.018 & 0.068 & 0.153 & 0.276 & 0.487 & 0.729 \\
 & \textsc{Refuted} & 0.035 & 0.048 & 0.075 & 0.121 & 0.198 & 0.110 \\
0.9 ($+0.0073$) & test rejects & 0.117 & 0.185 & 0.329 & 0.552 & 0.839 & 0.987 \\
 & \textsc{Confirmed} & 0.034 & 0.093 & 0.259 & 0.456 & 0.702 & 0.860 \\
 & \textsc{Refuted} & 0.022 & 0.031 & 0.036 & 0.043 & 0.067 & 0.012 \\
1.0 ($+0.0092$) & test rejects & 0.158 & 0.267 & 0.484 & 0.763 & 0.965 & 0.999 \\
 & \textsc{Confirmed} & 0.043 & 0.160 & 0.385 & 0.620 & 0.836 & 0.897 \\
 & \textsc{Refuted} & 0.011 & 0.011 & 0.017 & 0.013 & 0.009 & 0.001 \\
\bottomrule
\end{tabular}
\end{table}

\begin{table}[!htbp]
\centering
\caption{Sensitivity of arm~D to the generator (primary test on $S$). ``MDE80'' is the exit share reaching 80\% power at the stated number of events (n.r.: not reached). The last two columns are analytic extrapolations from the simulated standard deviation at 6{,}400 events, rounded to hundreds, not simulated cells. The last row is the generator of the first version, which violates the bound of Theorem~DR6 and is shown for comparison only.}
\label{pr:tab:sens}
\footnotesize
\setlength{\tabcolsep}{3pt}
\begin{tabular}{>{\raggedright\arraybackslash}p{4.6cm}rrrrrrrr}
\toprule
 & Break- & $\tau_M$ at & \multicolumn{4}{c}{MDE80 at events} & \multicolumn{2}{c}{Events for 80\%} \\
\cmidrule(lr){4-7}\cmidrule(lr){8-9}
Scenario & even & $\pi=1$ & 3{,}200 & 6{,}400 & 12{,}800 & 25{,}600 & $\pi=1$ & $\pi=0.8$ \\
\midrule
$f_1=\tfrac13$, shock of the first version (headline) & 0.52 & $+0.0092$ & n.r. & n.r. & 0.878 & 0.777 & 7{,}400 & 22{,}500 \\
$f_1=\tfrac12$, same shock & 0.76 & $+0.0034$ & n.r. & n.r. & n.r. & n.r. & 51{,}900 & $>10^6$ \\
$f_1=\tfrac13$, learnable-only shock, same public gain $0.10$ & 0.35 & $+0.0092$ & n.r. & n.r. & 0.834 & 0.696 & 7{,}400 & 14{,}000 \\
$f_1=\tfrac13$, learnable-only shock, private share $0.05$ only & 0.13 & $+0.0157$ & 0.902 & 0.674 & 0.514 & 0.402 & 2{,}200 & 4{,}100 \\
Step from two insiders to one (unrevealed share $0\to\tfrac13$), shock of the first version & 0.76 & $+0.0027$ & n.r. & n.r. & n.r. & n.r. & 83{,}600 & $>10^6$ \\
Full to zero revelation (inadmissible) & 0.28 & $+0.0220$ & 0.738 & 0.596 & not run & not run & & \\
\bottomrule
\end{tabular}
\end{table}

\paragraph{Reading the tables.} The Monte Carlo standard error is $0.009$ for a rate near $0.80$ with 2{,}000 replications and $0.0025$ for a rate near $0.025$ with 4{,}000. In the headline arm-D scenario the analytic value $(z_{0.975}+z_{\text{power}})\,\mathrm{sd}(\hat\tau_M)$ agrees with every simulated MDE in Table~\ref{pr:tab:power} to within $0.0002$, the simulated mean of $\hat\tau_M$ differs from a closed-form value (no quote noise, no tick) by at most $0.0006$, and fresh replications at the fifteen interpolated MDE values of Tables~\ref{pr:tab:power} and~\ref{pr:tab:sens} give power of $0.79$ to $0.81$ for the 80\% target and $0.89$ to $0.94$ for the 90\% target. With the unrevealed share set to zero the new generator reproduces the 26 arm-D cells of the first version at 1{,}600 events exactly.

\emph{Size.} Under the sharp null the primary test on $S$ rejects at $0.019$ to $0.030$ against a nominal $0.025$, and the rule never returned \textsc{Confirmed}, because the first-stage check fails when nothing changed. At the boundary of H0, where the shock bites and $\tau_M=0$, the test rejects at $0.023$ to $0.029$ and the rule returns \textsc{Confirmed} in $0.5\%$ to $1.9\%$ of runs. The size statement does not cover a violation of parallel trends (see below).

\emph{Arm D is underpowered at the size previously planned.} The reversal needs an exit share above $0.52$ to exist at all: below it the public gain outweighs the private loss and $\tau_M<0$. At full exit $\tau_M=+0.0092$, barely above the smallest effect of interest $\delta\approx0.0083$. The previous version of this plan called arm~D worth running with at least 3{,}200 events. Under the bound of Theorem~DR6 that is not so: at 3{,}200 events and full exit the primary test rejects in 48\% of runs and the verdict is \textsc{Confirmed} in 39\%; at 6{,}400 events the figures are 76\% and 62\%. The primary test first reaches 80\% power in the simulated sizes at 12{,}800 events, and then only for an exit share of $0.88$ or more ($0.78$ at 25{,}600); the analytic extrapolation for full exit is about 7{,}400 events. The \textsc{Confirmed} verdict, which also requires the design checks, reaches 80\% only at an exit share of $0.97$ at 12{,}800 events and $0.84$ at 25{,}600. These two shares are interpolated on the simulation grid, whose step in the exit share is $0.05$ and which is finer than the rows of Table~\ref{pr:tab:verdict}: at 25{,}600 events the verdict frequency is $0.729$ at $0.80$ and $0.823$ at $0.85$. Chapter~\ref{ch:empirical}'s Kalshi sample has 1{,}521 events and its Polymarket sample 400, so an arm-D study of the size of the existing panels cannot detect the reversal: at 1{,}600 events and full exit the test rejects in 27\% of runs. The model-free outcome $L$ does not reach 80\% power at any simulated size (at most 57\%, at 25{,}600 events and full exit). Arm~D should not be run with fewer than 12{,}800 events spread over the eight cells, and at that size it detects only near-total exit. It refutes the no-exit benchmark well: under that benchmark the verdict is \textsc{Refuted} in 84\% of runs at 3{,}200 events and 90\% at 6{,}400.

\emph{Arm T.} If all of about 2{,}400 pilot stocks have a binding spread, the test detects an excess rise in announcement variance of 31\% with 80\% power at $\alpha=0.025$ and 34\% at the first Holm step $0.0125$. With half of them binding the figures are 44\% and 49\%. These are simulated figures for the primary test; their limits, including a failure of size control under a proportional tick effect, are stated in Section~\ref{pr:sec:open-v12}.

\emph{Ceiling.} The two must-not-reject checks cap the frequency of any verdict other than \textsc{Uninformative} at about $0.90$ in arm~D and $0.95$ in arm~T.

\emph{The placebo check is weak, and arm D inherits that.} In the trend-violation scenario (price noise in treated marginal events that grows by $0.03$ per period, a magnitude chosen for illustration), the placebo still passes in 91\%, 90\%, 83\%, 74\%, 52\% and 24\% of runs at 800, 1{,}600, 3{,}200, 6{,}400, 12{,}800 and 25{,}600 events. With no true effect the decision rule returns \textsc{Confirmed} in up to 16\% of runs on $S$ (at 12{,}800 events) and up to 25\% on $L$ (at 25{,}600 events). Up to 12{,}800 events more data make this worse, not better. The consequence is written into the rule: a \textsc{Confirmed} verdict in arm~D is reported as \emph{supported conditional on parallel trends}, and counts as confirmation of Theorem~DR1 only when it is repeated in an arm-D setting with randomised or staggered exposure. A \textsc{Confirmed} verdict in arm~T cannot supply that confirmation, because arm~T concerns a different statement (Corollary~\ref{cs:cor:tick}, through the bridge and proxy assumptions of Section~\ref{pr:sec:theory}) and not Theorem~DR1. False refutations in the same scenario reach 23\% on $S$, and a downward differential trend would raise them, so a \textsc{Refuted} verdict in arm~D is also conditional on parallel trends.

\emph{False refutation of a true theory.} Because $\delta$ is $90\%$ of the largest rise the bound admits in this generator, a real but partial reversal is often labelled \textsc{Refuted}, which under the rule of Section~\ref{pr:sec:gates} means that a rise of at least $\delta$ is excluded. At an exit share of $0.6$ ($\tau_M=+0.0015$) this happens in 25\%, 42\% and 76\% of runs at 3{,}200, 6{,}400 and 25{,}600 events; at $0.8$ ($+0.0053$) in up to 20\%; at full exit in at most 1.7\%. In arm~D a \textsc{Refuted} verdict therefore rejects a rise of at least $\delta$ and not every rise above zero. Whether to keep $\delta=0.10\,\bar E_0$ with this reading or to lower it is a change of the registered rule and has to be decided, and recorded, before lock. In arm~T, under the rule $U<\delta$ that was simulated, the false-refutation rate is at most $0.3\%$ for $\kappa\ge0.2$.

\emph{What the simulation does not show.} The variance shares, the size and composition of the shock, the unrevealed share $f_1$, the contract ladder, and the tail and clustering parameters are assumptions. A real setting with a smaller public improvement, less private information, a larger unrevealed share, or stronger within-event dependence has a larger MDE. The sensitivity scenarios of Table~\ref{pr:tab:sens} were run for the outcome $S$ only.

\paragraph{Before lock.} Four items are open and each changes a number or a rule of this plan: (i) the arm-T slots of Section~\ref{pr:sec:open-v12}; (ii) the choice of the arm-D shock design among the scenarios of Table~\ref{pr:tab:sens}, from the candidate setting's own pre-period data; (iii) the decision on $\delta$; (iv) a re-run of the whole power analysis with parameters estimated from the pre-period rows, with the result recorded. Until these are done the protocol is a draft.

\providecommand{\preregslot}{}\renewcommand{\preregslot}[1]{\emph{[open: #1]}}
\section{Open design decisions (version 1.2, not locked)}
\label{pr:sec:open-v12}

None of the choices below has been made, and the lock is pending. For each decision a draft default is stated. A draft default is the option this version of the plan would register if nothing else were learned; it is not registered, and it binds only when it is entered in the slot of the decision with a date. An open slot is printed as \emph{[open: \ldots]}.

\paragraph{Decision 1: the smallest effect of interest in arm~D.}
The registered rule of version~1.1 is $\delta=c_\delta\,\bar E_0$ with $c_\delta=0.10$. The same $c_\delta$ sets the threshold of the model-free condition in the \textsc{Refuted} verdict, and both move together below. In the simulation $\bar E_0\approx0.0825$.
\begin{center}
\small
\begin{tabular}{llr>{\raggedright\arraybackslash}p{7.0cm}}
\toprule
Option & $c_\delta$ & $\delta$ (simulated) & Reading of \textsc{Refuted} \\
\midrule
A (version 1.1) & $0.10$ & $0.0083$ & a rise of at least a tenth of baseline is excluded \\
B & $0.05$ & $0.0041$ & a rise of at least a twentieth of baseline is excluded \\
C & $0.025$ & $0.0021$ & a rise of at least a fortieth of baseline is excluded \\
D & $0$ & $0$ & every rise is excluded at the 95\% interval \\
\bottomrule
\end{tabular}
\end{center}
Draft default, not registered: option~B ($c_\delta=0.05$) if the candidate setting is shown to match design S1 or S2 of Decision~2, and option~A if it matches S3. Table~\ref{pr:tab:delta} gives the reason. Under S1 at 12{,}800 events, option~B lowers the frequency of a \textsc{Refuted} verdict at an exit share of $0.6$ from $0.676$ to $0.148$, while the frequency against the no-exit benchmark stays at $0.898$. Under S3 at the same size it would lower the frequency against the benchmark from $0.876$ to $0.655$. The simulation moves the threshold of the model-free condition together with $\delta$; registering the two separately requires another run. The choice changes a registered rule.

\noindent Decision: \preregslot{A, B, C or D, with date and reason}

\paragraph{Decision 2: the arm-D shock and sample.}
The three designs are S1, the shock of Table~\ref{pr:tab:sens}, first row ($0.05$ of variance from the learnable and $0.05$ from the residual component); S2, learnable variance only with the same public gain of $0.10$; S3, learnable variance only with a gain of $0.05$. All three have $f_1=\tfrac13$. A shock in a real setting is not chosen by the analyst: the choice registered here is which design the candidate setting is shown to match, from the forecaster's verification record and pre-period rows.
\begin{table}[!htbp]
\centering
\caption{Arm~D verdict frequencies under alternative $c_\delta$ (2{,}000 replications per cell, same seeds and draws as the version~1.1 power cells). ``No exit'' is the benchmark with $\pi=0$ and a shock that bites, where \textsc{Refuted} is the intended verdict. At $\pi=0.6$ and $0.8$ a \textsc{Refuted} verdict is returned although exit occurs; whether $\tau_M$ is positive there depends on the design. \textsc{Confirmed} does not depend on $c_\delta$. Simulated design figures, not empirical results.}
\label{pr:tab:delta}
\footnotesize
\setlength{\tabcolsep}{4pt}
\begin{tabular}{lrlrrrrr}
\toprule
 & & & & \multicolumn{4}{c}{\textsc{Refuted} at $c_\delta$} \\
\cmidrule(lr){5-8}
Design & Events & Truth & \textsc{Confirmed} & $0.10$ & $0.05$ & $0.025$ & $0$ \\
\midrule
S1 & 3{,}200 & no exit & 0.000 & 0.852 & 0.715 & 0.593 & 0.452 \\
S1 & 3{,}200 & $\pi=0.6$ & 0.034 & 0.253 & 0.062 & 0.030 & 0.007 \\
S1 & 3{,}200 & $\pi=0.8$ & 0.153 & 0.075 & 0.012 & 0.003 & 0.000 \\
S1 & 12{,}800 & no exit & 0.000 & 0.899 & 0.898 & 0.893 & 0.863 \\
S1 & 12{,}800 & $\pi=0.6$ & 0.074 & 0.676 & 0.148 & 0.036 & 0.004 \\
S1 & 12{,}800 & $\pi=0.8$ & 0.487 & 0.198 & 0.006 & 0.000 & 0.000 \\
S2 & 3{,}200 & no exit & 0.002 & 0.645 & 0.376 & 0.245 & 0.133 \\
S2 & 3{,}200 & $\pi=0.6$ & 0.081 & 0.135 & 0.029 & 0.013 & 0.006 \\
S2 & 3{,}200 & $\pi=0.8$ & 0.203 & 0.037 & 0.006 & 0.004 & 0.002 \\
S2 & 12{,}800 & no exit & 0.000 & 0.903 & 0.829 & 0.686 & 0.420 \\
S2 & 12{,}800 & $\pi=0.6$ & 0.240 & 0.420 & 0.035 & 0.004 & 0.001 \\
S2 & 12{,}800 & $\pi=0.8$ & 0.630 & 0.106 & 0.001 & 0.000 & 0.000 \\
S3 & 3{,}200 & no exit & 0.002 & 0.362 & 0.177 & 0.112 & 0.056 \\
S3 & 3{,}200 & $\pi=0.6$ & 0.138 & 0.020 & 0.004 & 0.003 & 0.002 \\
S3 & 3{,}200 & $\pi=0.8$ & 0.280 & 0.004 & 0.001 & 0.001 & 0.000 \\
S3 & 12{,}800 & no exit & 0.001 & 0.876 & 0.655 & 0.374 & 0.131 \\
S3 & 12{,}800 & $\pi=0.6$ & 0.790 & 0.022 & 0.000 & 0.000 & 0.000 \\
S3 & 12{,}800 & $\pi=0.8$ & 0.878 & 0.001 & 0.000 & 0.000 & 0.000 \\
\bottomrule
\end{tabular}
\end{table}
Draft default, not registered: 12{,}800 events whichever design applies, and a setting in which the shock moves only privately learnable variance (S2 or S3), because the theorems under test concern variance that a trader could learn. At 3{,}200 events and full exit the verdict is \textsc{Confirmed} in $0.385$, $0.365$ and $0.428$ of runs under S1, S2 and S3; at 12{,}800 events the frequencies are $0.836$, $0.821$ and $0.892$. Under S3 at 3{,}200 events the primary test rejects in $0.90$ of runs at full exit, but the first-stage check passes in only $0.61$, so that $0.45$ of runs end \textsc{Uninformative}.

\noindent Decision: \preregslot{S1, S2 or S3; number of events (3{,}200 or 12{,}800 or other)}

\paragraph{Arm T: minimum detectable effect with the comparison leg.}
The clusters are stocks with a binding pre-pilot spread, one third in $M$ and two thirds in $N_{\mathrm{bind}}$. The comparison leg multiplies the standard error by about $1.22$ (variance by about $1.5$).
\begin{table}[!htbp]
\centering
\caption{Arm~T minimum detectable excess rise $\kappa$ in announcement variance under the intersection-union test, with no intensive-margin effect. ``ach.'' is power in fresh replications. Power refers to the primary test, not to the \textsc{Confirmed} verdict. Simulated design figures, not empirical results.}
\label{pr:tab:power-armT}
\footnotesize
\setlength{\tabcolsep}{2.4pt}
\begin{tabular}{llrrrrrrrr}
\toprule
 & & & & \multicolumn{3}{c}{80\% power} & \multicolumn{3}{c}{90\% power} \\
\cmidrule(lr){5-7}\cmidrule(lr){8-10}
Test & Binding stocks & $\tau(0)$ & Break-even & MDE & $\tau_M$ & ach. & MDE & $\tau_M$ & ach. \\
\midrule
T, IUT, $\alpha=0.025$ & 1{,}200 & $-0.0023$ & n/a & 0.444 & $+0.409$ & 0.796 & 0.517 & $+0.473$ & 0.903 \\
T, IUT, $\alpha=0.025$ & 1{,}800 & $+0.0000$ & n/a & 0.351 & $+0.328$ & 0.782 & 0.418 & $+0.385$ & 0.902 \\
T, IUT, $\alpha=0.025$ & 2{,}400 & $-0.0016$ & n/a & 0.309 & $+0.286$ & 0.807 & 0.356 & $+0.330$ & 0.900 \\
T, IUT, $\alpha=0.0125$ & 1{,}200 & $-0.0023$ & n/a & 0.491 & $+0.450$ & 0.804 & 0.571 & $+0.521$ & 0.908 \\
T, IUT, $\alpha=0.0125$ & 1{,}800 & $+0.0000$ & n/a & 0.394 & $+0.364$ & 0.807 & 0.455 & $+0.418$ & 0.899 \\
T, IUT, $\alpha=0.0125$ & 2{,}400 & $-0.0016$ & n/a & 0.340 & $+0.316$ & 0.812 & 0.395 & $+0.363$ & 0.916 \\
\bottomrule
\end{tabular}
\end{table}

\begin{table}[!htbp]
\centering
\caption{Arm~T simulated error rates for 1{,}200/1{,}800/2{,}400 binding-spread stocks (20{,}000 replications each). $c$ is a proportional rise in announcement variance common to $M$ and $N_{\mathrm{bind}}$. ``$\tau_M$ only'' is the superseded test. \textsc{Confirmed} and \textsc{Refuted} are verdict frequencies under the amended rule at $\alpha=0.025$.}
\label{pr:tab:fpr-armT}
\scriptsize
\setlength{\tabcolsep}{3pt}
\begin{tabular}{p{4.2cm}ccccc}
\toprule
 & $\tau_M$ only & \multicolumn{2}{c}{IUT rejects} & \multicolumn{2}{c}{Verdict (IUT)} \\
\cmidrule(lr){3-4}\cmidrule(lr){5-6}
Scenario & $\alpha=.025$ & $\alpha=.025$ & $\alpha=.0125$ & \textsc{Conf.} & \textsc{Ref.} \\
\midrule
Sharp null & .025/.024/.025 & .011/.011/.011 & .005/.005/.005 & .001/.000/.000 & .003/.005/.006 \\
Shock bites, no effect ($c=0$) & .025/.025/.025 & .011/.012/.011 & .005/.005/.006 & .010/.011/.011 & .132/.181/.227 \\
Boundary: $\tau_M=\tau_{N,\mathrm{bind}}>0$, $c=0.05$ & .059/.076/.087 & .017/.019/.020 & .009/.008/.009 & .016/.018/.019 & .062/.071/.086 \\
Boundary: $\tau_M=\tau_{N,\mathrm{bind}}>0$, $c=0.10$ & .131/.173/.219 & .023/.023/.022 & .011/.011/.012 & .022/.022/.022 & .025/.025/.025 \\
Boundary: $\tau_M=\tau_{N,\mathrm{bind}}>0$, $c=0.20$ & .368/.506/.624 & .024/.027/.024 & .012/.014/.012 & .023/.025/.022 & .002/.001/.001 \\
Boundary: $\tau_M=\tau_{N,\mathrm{bind}}>0$, $c=0.30$ & .655/.822/.918 & .025/.025/.023 & .012/.012/.012 & .023/.023/.022 & .000/.000/.000 \\
Boundary: $\tau_M=\tau_{N,\mathrm{bind}}>0$, $c=0.50$ & .966/.995/1.000 & .026/.024/.026 & .013/.011/.013 & .025/.023/.024 & .000/.000/.000 \\
Boundary: $\tau_M=\tau_{N,\mathrm{bind}}>0$, $c=1.00$ & 1.000/1.000/1.000 & .024/.026/.025 & .012/.012/.013 & .023/.024/.024 & .000/.000/.000 \\
Boundary: $\tau_M=0$, $\tau_{N,\mathrm{bind}}<0$ & .025/.024/.025 & .025/.024/.025 & .013/.011/.013 & .024/.023/.023 & .133/.178/.226 \\
Violation: $M$ loss level $\times1.10$, $c=0.20$ & .380/.517/.642 & .033/.033/.034 & .016/.017/.017 & .031/.031/.032 & .002/.002/.001 \\
Violation: $M$ loss level $\times1.25$, $c=0.20$ & .387/.532/.655 & .043/.050/.055 & .023/.027/.030 & .041/.048/.053 & .003/.001/.001 \\
\bottomrule
\end{tabular}
\end{table}

\paragraph{Proportional-loss stress test.}
Size at the boundary $\tau_M=\tau_{N,\mathrm{bind}}>0$ holds when a common effect adds the same amount of loss in both strata. If the effect of the tick is proportional and the loss level of $M$ differs from that of $N_{\mathrm{bind}}$, the difference in differences is not zero without exit and the test does not control its size. With $M$ $25\%$ above, at $2{,}400$ binding stocks and $\alpha=0.025$, rejection is $0.055$ at $c=0.2$, $0.122$ at $c=0.5$ and $0.275$ at $c=1$; with $M$ $10\%$ above it is $0.034$, $0.054$ and $0.083$. Two remedies, neither of them simulated, are to state each stratum's effect relative to its own pre-period loss (or in logs), or to register a level-balance check.

\paragraph{What the arm-T figures do not cover.}
The simulated \textsc{Refuted} verdict uses $U<\delta$ only, whereas the registered rule of Section~\ref{pr:sec:gates} is $\min\{U,U_{\mathrm{diff}}\}<\delta$. The \textsc{Refuted} frequencies above are therefore not those of the registered rule; the registered rule refutes at least as often. The requirement $\hat\tau_M>\Delta R_{\mathrm{sens}}$ for \textsc{Confirmed} is not simulated. The placebo check is applied to $\tau_M$ only. No trend violation was simulated in arm~T. The deposited estimator code does not yet form $N_{\mathrm{bind}}$ or the two-leg $p$-value.

\paragraph{Slots to fill before lock.}
The draft default for arm~T is not to lock it until every slot below is filled.
\begin{itemize}
\item Number of binding-spread pilot stocks, from pre-pilot rows, and the matching row of Table~\ref{pr:tab:power-armT}: \preregslot{count}
\item Remedy for the proportional-loss problem, with its own simulation: \preregslot{relative contrast, log contrast, balance check, or none with reason}
\item Arm-T \textsc{Refuted} rule as registered, re-simulated: \preregslot{error rates under $\min\{U,U_{\mathrm{diff}}\}$}
\item $c_\delta$ for arm~T (not simulated for any value other than $0.10$): \preregslot{value}
\item SHA-256 of the estimator code that implements the two-leg rule: \preregslot{digest}
\item Re-run with parameters estimated from pre-period rows: \preregslot{result file and digest}
\end{itemize}

\section{Deviations, blinding, and reporting}

The analyst computes the frozen lists and the baseline $\bar E_0$ from pre-shock rows only; post-shock outcomes are retrieved after lock. The pipeline is run once on the full file, and its JSON output, with the SHA-256 digest of the input, is deposited unedited. Any departure from this plan is listed in a deviations table with its reason and with the result under the original plan next to the result under the departure. All verdicts are reported, including \textsc{Uninformative} and \textsc{Refuted}. In keeping with the reproducibility section of Chapter~\ref{ch:empirical}, the raw rows, manifests, and scripts are deposited with the result, so that a reader can regenerate every number.

\endgroup

\part*{Formal verification, satellites and open problems}\addcontentsline{toc}{part}{Formal verification, satellites and open problems}
\chapter{Lean 4 and the scope of formal proofs}
\label{ch:lean-boundary}

\section{Scope of the build distributed with this edition}
\label{lean:sec:build}

A formal implication has two uses here. It identifies exactly which inputs
suffice for an inequality, and it isolates the step at which a model must
supply them. For example, an inequality for a stationary second moment
can be a theorem over the reals even when identifying that moment with a
filtering error requires a stochastic integral.

The build distributed with this edition uses Lean 4.36.0 and Mathlib
v4.36.0 at revision\par
\noindent\texttt{fc4f59e577feb1a4956671bc04ac18aaaf8cd842}.\par
The accompanying repository registers all 133 modules in the six
libraries of its \texttt{lakefile.lean} and builds them in continuous
integration. The sixth library, \texttt{FamaV400}, holds the two
single-file modules added in Edition v40.0, which
Section~\ref{lean:sec:v40} describes. The counts of this section cover
the 131 modules of the first five libraries; together with those two the
edition has 133 modules.
\begin{center}
\begin{tabular}{lrrrr}
\hline
Library & Modules & Lines & Bytes & Declarations\\
\hline
\texttt{Fama} (core) & 71 & 43,682 & 2,049,352 & 2,510\\
\texttt{FamaCited} (cited, single file) & 18 & 10,651 & 499,968 & 537\\
\texttt{FamaMultifile} (cited, multi-file) & 36 & 14,220 & 704,988 & 813\\
\texttt{FamaV380} (Section~\ref{lean:sec:v38}) & 3 & 735 & 32,113 & 46\\
\texttt{FamaV390} (Section~\ref{lean:sec:v39}) & 3 & 1,013 & 44,147 & 53\\
\hline
First five & 131 & 70,301 & 3,330,568 & 3,959\\
\hline
\end{tabular}
\end{center}
Lines are newline counts. The last column counts the source declarations
that begin with the keyword \texttt{theorem} or \texttt{lemma} (3,077
\texttt{theorem} and 882 \texttt{lemma} declarations in all; 2,085 and
425 in \texttt{Fama}, 462 and 75 in \texttt{FamaCited}, 455 and 358 in
\texttt{FamaMultifile}, 22 and 24 in \texttt{FamaV380}, 53 and none in
\texttt{FamaV390}), private
ones included, after comments have been removed. It was recomputed from
the distributed source files for this edition. A declaration in this
sense need not correspond to a separate economic proposition: the count
includes helper lemmas and numerical instances (the compiled environment
of the first three libraries contains 7,540 theorem constants among 9,744
constants in all).

The core library consists of 53 modules
(31,858 lines, 1,920 declarations), 13 further modules (9,558 lines, 512
declarations;
Section~\ref{lean:sec:standalone}), and five modules that start from
discrete-time random variables or finite probability spaces (2,266
lines, 78 declarations; Section~\ref{lean:sec:process}). Each core
module other than \texttt{LawIVBridge} (which imports
\texttt{LawIVPriceProcess} and \texttt{LawIVGameLink}) and each
module of \texttt{FamaCited} imports only Mathlib. The multi-file library
consists of 8 cited targets (4,234 lines, 247 declarations) and the 28
modules they import (9,986 lines). One of the 28, \texttt{Base}, contains
definitions only. The 8 targets and their 28 dependencies are all part
of the build.

From the \texttt{lean} directory, \texttt{lake exe cache get} retrieves
the matching Mathlib objects and \texttt{lake build} builds the six
libraries (the modules of \texttt{FamaV380}, \texttt{FamaV390} and
\texttt{FamaV400} are described in Sections~\ref{lean:sec:v38},
\ref{lean:sec:v39} and~\ref{lean:sec:v40}). The
recorded clean build is that of the 125 modules of the first three
libraries, which completes with no error (18,502 jobs, reusing the
18,249 Mathlib targets); each of the six modules of \texttt{FamaV380}
and \texttt{FamaV390} imports only Mathlib and compiles with no error
under the same toolchain. The 125-module build log contains 148 compiler messages
with a source position (unused variables and \texttt{simp} arguments,
deprecated names, proof simplification hints), none of them in the 13
modules of Section~\ref{lean:sec:standalone} and one in the five modules
of Section~\ref{lean:sec:process} (an unused section variable
\texttt{IsProbabilityMeasure P} in \texttt{LawIIIPriceProcess},
line~611), together with Lake's advisory hints about the Mathlib module
system. All 131 modules of the first five libraries can be imported into one environment, since
\texttt{FamaV380} and \texttt{FamaV390} live in their own namespaces and
share no module or declaration name with each other or with the other
three libraries.

A scan of the 131 source files of the first five libraries with comments and string literals
removed finds no \texttt{sorry}, \texttt{admit}, \texttt{sorryAx},
\texttt{native\_decide}, \texttt{unsafe}, \texttt{implemented\_by},
\texttt{extern} or \texttt{opaque}, and no declaration of an
\texttt{axiom}. A transitive environment audit over every one of the
9,744 constants of the first three libraries, together with
\texttt{\#print axioms} on the 63 declarations of \texttt{FamaV380} and
the 50 public declarations of \texttt{FamaV390},
finds zero user axiom declarations and reaches only \texttt{propext},
\texttt{Classical.choice} and \texttt{Quot.sound}. All 955
\texttt{\#print axioms} lines in the 125-module build log likewise report
subsets of those three axioms (954 use only \texttt{propext},
\texttt{Classical.choice} and \texttt{Quot.sound}; one uses no axiom).

\begingroup
\renewcommand{\_}{\textunderscore\allowbreak}
\sloppy
\section{The thirteen modules added to the core library}
\label{lean:sec:standalone}

Thirteen further modules are core modules of
the build. Table~\ref{lean:tab:new13} gives their sizes. The list below
states, for each, the main theorems by name, the model inputs that enter
as definitions or hypotheses, and the statement of this monograph whose
proof the module supports. In every case the module checks a
deterministic or finite-state core. No module constructs a
continuous-time process, a filter or a stochastic integral, and none
formalizes the passage from the model to the formulas it starts from.
Section~\ref{lean:sec:process} describes five further files that
derive part of that passage from random variables.

\begin{table}[ht]
\centering
\caption{The 13 modules added to the core library. Declarations:
\texttt{theorem} and \texttt{lemma} declarations, private ones in
parentheses.}\label{lean:tab:new13}
\small
\begin{tabular}{@{}lrr@{\qquad}lrr@{}}
\hline
Module & Lines & Decl. & Module & Lines & Decl.\\
\hline
\texttt{JointBudgetCore} & 359 & 24 & \texttt{BeyondLinearCore} & 531 & 34\\
\texttt{DR6RationalCore} & 267 & 27 & \texttt{UniformScalingCore} & 886 & 40\\
\texttt{LawIBundleLink} & 903 & 56 (1) & \texttt{IdentificationCore} & 2,001 & 55 (14)\\
\texttt{LawIIIGameLink} & 592 & 35 & \texttt{DeltaComparativeCore} & 1,050 & 54\\
\texttt{LawIVGameLink} & 1,334 & 58 & \texttt{JointFourLawsCore} & 326 & 36\\
\texttt{LawIIJumpCore} & 593 & 40 & \texttt{HiddenEntryFrontierCore} & 351 & 22\\
\texttt{PhiStarLowerBound} & 365 & 31 (3) & & & \\
\hline
\end{tabular}
\end{table}

\begin{description}[font=\normalfont\ttfamily, style=nextline, leftmargin=1.2em, itemsep=3pt]
\item[LawIBundleLink]
Finite state space with full support and partition conditional
expectations. Proved: the forecast projection and the quadratic value of
information (\texttt{projection}, \texttt{quadratic\_value}); Law~I for
separable purchases, also with a conditional fee and with public
tolerance (\texttt{datewise}, \texttt{datewise\_condFee},
\texttt{public\_tolerance}); the bundled bound under ex ante
participation, on every remaining horizon, and for optimal irreversible
exit plans (\texttt{bundled\_ex\_ante}, \texttt{bundled\_tail},
\texttt{exists\_optimal}, \texttt{bundled\_of\_optimal\_exit}); the
equality case (\texttt{bundled\_eq\_iff}); and a counterexample with four
states and two dates in which the date-by-date bound fails and the bundled
bound holds (\texttt{datewise\_fails}, \texttt{bundled\_holds}).
Inputs: the value bound and the financing condition of Theorem~M are
hypotheses (\texttt{ValueBound}, \texttt{Financing}). Supports Theorem~M
and the bundled form \eqref{eq:lawone-bundle} in
Chapter~\ref{sec:law}, in finite state spaces only.

\item[LawIIIGameLink]
Proved: the impact identity of the Gaussian projection
(\texttt{proj\_impact}); the expansion of the one-auction deviation
objective and the uniqueness of the optimal order
(\texttt{J\_expand}, \texttt{best\_response\_unique},
\texttt{A\_lt\_one\_of\_best\_response}); the matching of Bellman
coefficients (\texttt{bellman\_coefficients}); the recursion
\(F(r_t)=qB(r_{t+1})\) (\texttt{game\_recursion}); the root equation
\eqref{eq:law3-root} (\texttt{game\_root\_equation}); the profit series
and its agreement with the value function (\texttt{profit\_tsum},
\texttt{value\_eq\_piN}).
Inputs: the projection formulas for the price impact and the variance
ratio and the quadratic objective are definitions; strategies are linear
by construction; \texttt{game\_root\_equation} assumes that the variance
ratio is the same at two consecutive auctions and does not derive
stationarity. Supports the step from the optimality conditions to the
root equation in Theorem~U (Section~\ref{sec:law3-model}).
The file \texttt{LawIIIPriceProcess} of
Section~\ref{lean:sec:process} derives the projection formula and the
continuation value that are inputs here.

\item[DR6RationalCore]
Proved: monotonicity of the monopoly root parametrization and of the loss
factor (\texttt{qT\_strictMono}, \texttt{phi1\_strictAnti}); exact
rational values at the cut \(t_0=13/16\), both below \(2/3\)
(\texttt{cut\_q\_lt}, \texttt{cut\_f\_lt}); the bound \(R<2/3\) in three
cases (\texttt{R\_lt\_two\_thirds}); and that \(2/3\) is the least upper
bound and is not attained (\texttt{exit\_isLUB},
\texttt{exit\_not\_attained}).
Inputs: the monopoly root equation \(2t^2-1=qt^3\) and the formula for
\(f_1\) are definitions; which values of \((\rho,f_j,f_i)\) can occur at
an exit step is the case hypothesis of \texttt{R\_lt\_two\_thirds}.
Supports Theorem~DR6 (Section~\ref{sec:dr6}).

\item[UniformScalingCore]
Proved: for a root of the equation of Theorem~U with \(n\ge2\) and
\(0<q<1\), the bounds
\(\tfrac23 Aqn^{-3/2}<\pi_n<\sqrt2\,C_2Aqn^{-3/2}\)
(\texttt{rent\_sandwich}, from \texttt{lt\_R} and \texttt{R\_lt}); the
enclosure \(2.597<\sqrt2\,C_2<2.598\) (\texttt{rho\_s2\_bounds}); that
both constants are approached at \(n=2\) (\texttt{constants\_sharp}); the
rate \texttt{R\_rate}; and the non-asymptotic bounds on the count and on
the error (\texttt{count\_sandwich}, \texttt{V\_sandwich},
\texttt{joint\_scaling}).
Inputs: the root equation and the rent formula are definitions, and a
root for every \(n\ge2\) is supplied as a hypothesis in the count
theorems. The count is defined as the largest \(n\ge2\) with
\(\pi_n\ge k\). That this is the free-entry count uses rent descent,
which this module does not contain. Supports
Theorems~\ref{uj:main} and \ref{uj:six}.

\item[LawIVGameLink]
Proved: the best-response identity against a frozen linear price rule and
optimality from the first-order condition (\texttt{br\_identity},
\texttt{br\_of\_foc}); that equilibria of \(N\) insiders are exactly the
symmetric profiles solving one scalar equation (\texttt{equil\_iff});
existence, uniqueness and strict decrease of \(V_N\), with
\(V_N\to2k\) (\texttt{existsUnique\_VN}, \texttt{VN\_strictAnti},
\texttt{VN\_tendsto}); profit \(\Phi(V_N)/N\) (\texttt{profit\_eq});
the envelope for arbitrary rented capacities
(\texttt{rented\_envelope}); the monopoly cubic, the peak \(F_c\) and the
jump of the least solvent variance (\texttt{V1\_cubed},
\texttt{Phi\_lt\_Fc}, \texttt{collapse}); the entry staircase
(\texttt{staircase}); existence and uniqueness of the equilibrium
(\texttt{existsUnique\_equil}); and non-existence for a Brownian monopoly
(\texttt{no\_equil\_brownian\_monopoly}).
Inputs: the stationary payoff of a linear profile is a definition, so the
Kalman--Bucy step is not checked; an equilibrium is a stable stationary
linear profile; in \texttt{rented\_envelope} the filtering identity
\((\sum_i b_i)V=c(V)\) is a hypothesis; uniqueness at \(a=0\) requires
\(N\ge2\). Supports Theorem~CAP in Chapter~\ref{sec:cap}, within
stationary linear profiles.
The files \texttt{LawIVPriceProcess} and \texttt{LawIVBridge} of
Section~\ref{lean:sec:process} derive this equilibrium definition from a
discrete-time price process, in the limit of a vanishing period.

\item[JointBudgetCore]
Proved: the pooling inequalities (\texttt{titu\_two},
\texttt{titu\_sum}); the capacity identity (\texttt{capacity\_slack},
\texttt{capacity\_amgm}); the budget identity with five slack terms
(\texttt{budget\_identity}); the implication from solvency to \(r<1\),
\(2k<G\) and \(F+\chi R\le c(1-r)\) (\texttt{joint\_bound}); the
stationary roots (\texttt{riccati\_root}, \texttt{lq\_root}); the regime
boundary and strict superadditivity in the closed-form case
(\texttt{cf\_regime}, \texttt{cf\_superadd}).
Inputs: the revenue cap, the cost bound and the stationary filtering
relations are hypotheses over the reals. The theorem
\texttt{superadditive\_floor} is only the order fact that lower bounds on
two summands add; it proves neither floor. Supports the algebraic steps
of Theorem~\ref{jt:thm:joint}.
The file \texttt{JointBudgetProcess} of
Section~\ref{lean:sec:process} derives a one-period discrete form of the
revenue cap and the joint floor.

\item[JointFourLawsCore]
Proved, in units \(V_{\mathrm I}=1\): the parametrization
\((y-1/y)^3=4\beta\) has exactly one solution \(y>1\)
(\texttt{existsUnique\_y}); the gap formula (\texttt{gap\_eq}); strict
superadditivity (\texttt{one\_add\_beta\_lt\_VJ}); the sharp upper bound
with \(y_\star\) the root in \((1,\infty)\) of \(y^3=(y^2-1)^2\), and its
equality case (\texttt{ystar\_unique}, \texttt{VJ\_le\_ystar},
\texttt{VJ\_eq\_ystar\_iff}, \texttt{attained}); that the rounded
constant \(1.905\) fails (\texttt{not\_VJ\_le\_1905}) while \(1.90517\)
holds (\texttt{universal\_superadditivity}); and the crossover at
\(\beta=16/(5\sqrt5)\) (\texttt{crossover},
\texttt{information\_wedge\_larger\_iff}).
Inputs: the closed form \(V_{\mathrm J}=y(y^2+3)/4\) is a definition, so
part (C1) of Theorem~\ref{fl:thm:C} is not checked; the asymptotics (C3)
are not formalized. Supports parts (C2), (C4) and (C5) of
Theorem~\ref{fl:thm:C} in Section~\ref{mod:fl}.

\item[BeyondLinearCore]
Proved: the spectrum bound \(\mu_k\le n/(n+1)<1\)
(\texttt{rigidity\_spectrum}) and its derivation from the linear
equilibrium coefficients (\texttt{mu\_from\_price\_response}); that an
operator on polynomials with these leading coefficients has no nonzero
fixed point (\texttt{rigidity\_no\_deformation}); the one-insider error
with correlated signals and its limit \(1-2\rho/3\)
(\texttt{correlated\_one\_insider}, \texttt{one\_insider\_limit}); for
the binary one-shot auction the identity
\(\mathbb E\tanh\ell=\mathbb E\tanh^2\ell\), the derivative of the
expected margin, the unique positive solution \(a^\ast=s/\sqrt n\) of the
symmetric first-order condition and strict descent of profit
(\texttt{integral\_tanh\_eq\_sq}, \texttt{hasDerivAt\_G},
\texttt{symmetric\_equilibrium}, \texttt{binary\_one\_shot}).
Inputs: that the linearized equilibrium operator does not raise the
degree and acts on leading coefficients by \(\mu_k\) is a hypothesis of
\texttt{rigidity\_no\_deformation}; strict monotonicity of the binary
minimum mean-square error is a hypothesis of \texttt{binary\_one\_shot};
the binary result characterizes the first-order condition and does not
verify a global best response. Supports
Theorem~\ref{bl:thm:rigid}, Proposition~\ref{bl:prop:binary} and the
one-insider statement in Corollary~\ref{bl:cor:law}.

\item[PhiStarLowerBound]
Proved: \(\int_0^1\arcsin(1-u^2)\,du=2\sqrt2-2\)
(\texttt{integral\_arcsin\_one\_sub\_sq}); the binary constants
\(0.472<\phi_{\mathrm{bin}}<0.473\) and \(0.797<\kappa_{\mathrm{bin}}<0.798\)
(\texttt{phiBinary\_bounds}, \texttt{kappaBinary\_bounds}); for weights
\(w_j\ge0\) with \(w_0=0\) and \(\sum_jw_j=1\), the bounds
\(\tfrac13+\tfrac2{15}(1-w_1)\le\phi^\ast\le1-\tfrac23w_1\)
(\texttt{Weights.lower}, \texttt{Weights.upper}); \(\kappa\le1\)
(\texttt{kappa\_le\_one}); and that \(\phi^\ast=\tfrac13\) forces the
Gaussian law (\texttt{gaussian\_of\_phiStar\_eq\_third}).
Inputs: the equilibrium theorem, Mehler's formula and the Hermite
expansion are assumed; \(\phi^\ast\) is defined as the series
\(\sum_jw_j(1-a_j)\), and \(w_1=\kappa^2\) is a hypothesis. Supports
Corollaries~\ref{ng:cor:extremal} and \ref{ng:cor:binary}.

\item[LawIIJumpCore]
Proved: bounds, monotonicity and the limit at zero of the jump premium
(\texttt{Phi\_le}, \texttt{Phi\_strictMonoOn},
\texttt{Phi\_tendsto\_zero\_nhdsGT}); convexity of the logarithmic term
(\texttt{convexOn\_log\_term}); existence and uniqueness of the positive
root \(v_J\) (\texttt{existsUnique\_root}); that the floor inequality
holds exactly when \(v_J\le v\) (\texttt{floor\_iff}); \(w<v_J\) when
jumps are present (\texttt{w\_lt\_vJ}); comparative statics and the
vanishing-jump limit (\texttt{vJ\_mono}, \texttt{vJ\_tendsto\_w}); and a
lower limit under a vanishing remainder
(\texttt{eventually\_gt\_of\_approx\_floor}).
Inputs: the floor inequality itself, with its entropy remainder tending
to zero, is a hypothesis. No jump process and no entropy power inequality
is formalized. Supports the deterministic part of
Theorem~\ref{jn:thm:epi}.
The file \texttt{JumpFloorFinite} of
Section~\ref{lean:sec:process} assembles the floor inequality from
hypotheses closer to the primitives.

\item[IdentificationCore]
Proved: the public moments determine \((a,\sigma_z,\lambda)\)
(\texttt{public\_moments\_invert}); the characterization of stationary
linear equilibria with a common report
(\texttt{StationaryEquil.characterize}); observational equivalence and
explicit pairs of equilibria with the same public law and different
\((k,V,N)\) (\texttt{observational\_equivalence},
\texttt{non\_identifiability\_witness}, also for the Law~IV economy); the
sharp solvency set (\texttt{solvency\_identified\_set\_sharp}); point
identification from one activity variable
(\texttt{point\_identification\_from\_activity}); the inversion of the
one-lot economy (\texttt{batch\_count\_inversion},
\texttt{batch\_full\_observable\_inversion},
\texttt{effective\_spread\_redundant}); existence and uniqueness of the
root and strict descent of profit (\texttt{lawIII\_root\_existsUnique},
\texttt{lawIII\_pi\_strict\_anti}); the entry count and the sharp set of
entry costs (\texttt{entry\_nash\_count\_iff},
\texttt{k\_identified\_set\_sharp}); the dimensionless coordinate
(\texttt{dimensionless\_z\_bracket}); and the moment inversion under
symmetric mixing (\texttt{mixed\_entry\_moment\_inversion}).
Inputs: the public moments are defined by their closed forms in
\((a,\sigma_z,\lambda)\) and are not derived from a price process; an
equilibrium is defined through the reduced stationary payoff. One
statement is weaker than its name: in
\texttt{batch\_unidentified\_without\_dates} the clause on equal
price-change variances is an instance of reflexivity. Its content is that
\(r=13/25\) solves the root equation for \(n=1\) and for \(n=2\) at two
values of \(q\) in \((0,1)\). Supports Theorems~\ref{id:thm:lot},
\ref{id:thm:equiv} and \ref{id:thm:point},
Propositions~\ref{id:prop:spread}, \ref{id:prop:mixed} and
\ref{id:prop:public}, and Corollaries~\ref{id:cor:kbounds},
\ref{id:cor:z}, \ref{id:cor:solv} and \ref{id:cor:lawfour}.

\item[DeltaComparativeCore]
Proved: existence and uniqueness of the root with explicit upper bounds
and the derivative of the root in \(q\) (\texttt{exists\_root},
\texttt{root\_unique}, \texttt{hasDerivAt\_rstar}); strict decrease of
the normalized monopoly rent in \(\nu\Delta\)
(\texttt{monopoly\_logDeriv\_neg}, \texttt{strictAntiOn\_pihat\_one});
the reciprocal-root parametrization of the profit factor
(\texttt{Theta\_param}, \texttt{H\_partial\_fraction}); the slope
inequality at every equilibrium point for \(n\ge2\)
(\texttt{duopoly\_slope\_gap}, \texttt{slope\_gap}); and monotonicity of
the fixed-count error in \(q\) and in the interval
(\texttt{strictAntiOn\_f}, \texttt{strictMonoOn\_f\_clock}).
Inputs: the root function and the profit factor are definitions. For
\(n\ge2\) the module proves the slope inequality that the proof of
unimodality uses and does not state unimodality itself. The phase
portrait and the identification theorems of the appendix are not
formalized. Supports Lemma~\ref{cs:lem:param}, the monopoly part and the
key inequality of Theorem~\ref{cs:thm:rent-shape}, and
Lemma~\ref{cs:lem:fn-mono} in Appendix~\ref{app:delta_cs}.

\item[HiddenEntryFrontierCore]
With \(\Phi(U)=\inf_{c>-1}\sqrt{2I_0(c)(1+cU)}\) and
\(I_0(c)=\int_0^1x/(1+cx)\,dx\), proved: \(\Phi(2/3)=1\) and
\(\Phi(U)<1\) elsewhere on \([0,1]\), so \(\Phi(1-V)\le1\) with equality
only at \(V=1/3\) (\texttt{frontier\_peak}); \(V_{\min}(z)>0\) for every
\(z>0\), and \(V_{\min}(z)\le V\) for every \(V\) compatible with
\(z(1-V)\le\Phi(1-V)\) (\texttt{Vmin\_pos}, \texttt{Vmin\_le}); and that
the Poisson inequality excludes all \(V\le1/3\) exactly when
\(z>1/\ln3\) (\texttt{poisson\_threshold\_iff},
\texttt{poisson\_floor}).
Inputs: the frontier inequality \(\Pi/G_{\max}\le\Phi(1-\bar V)\), the
absence floor and the entry condition are hypotheses. Monotonicity of
\(V_{\min}\) and the bound \(V_{\min}(z)\ge1-2/z^2\) are not formalized.
Supports the peak of \(\Phi\) in Theorem~\ref{he:thm:frontier}, the
positivity \(V_{\min}(z)>0\) in Theorem~\ref{he:thm:floor} and the
threshold \(1/\ln3\) in Corollary~\ref{he:cor:third} of
Appendix~\ref{app:hidden_entry}.
\end{description}

\section{Five modules that start from random variables}
\label{lean:sec:process}

The modules of Section~\ref{lean:sec:standalone} take projection
formulas, filtering relations or floor inequalities as inputs. The five
core modules of Table~\ref{lean:tab:process} derive some of these inputs,
in discrete time or on finite probability spaces, and are built as part
of the \texttt{Fama} library in Section~\ref{lean:sec:build}.
\texttt{LawIVBridge} imports \texttt{LawIVPriceProcess} and the core
module \texttt{LawIVGameLink}; each of the other four imports only
Mathlib. All five compile with no error in the
\texttt{lake build}. Their build output contains one linter warning (an
unused section variable \texttt{IsProbabilityMeasure P} in
\texttt{LawIIIPriceProcess}, line~611). They contain no \texttt{sorry},
\texttt{admit} or \texttt{native\_decide} and declare no axiom, and the
transitive environment audit and the 34 \texttt{\#print axioms} checks
printed by these modules show only \texttt{propext},
\texttt{Classical.choice} and \texttt{Quot.sound}.

\begin{table}[ht]
\centering
\caption{The five price-process and finite-probability modules in
\texttt{Fama}. Declarations: \texttt{theorem} and
\texttt{lemma} declarations (37 \texttt{theorem} and 41 \texttt{lemma}
in all).}\label{lean:tab:process}
\small
\begin{tabular}{@{}lrr@{}}
\hline
Module & Lines & Decl.\\
\hline
\texttt{LawIIIPriceProcess} & 754 & 33\\
\texttt{LawIVPriceProcess} & 529 & 10\\
\texttt{LawIVBridge} & 105 & 2\\
\texttt{JointBudgetProcess} & 676 & 27\\
\texttt{JumpFloorFinite} & 202 & 6\\
\hline
Total & 2,266 & 78\\
\hline
\end{tabular}
\end{table}

\paragraph{Law III (\texttt{LawIIIPriceProcess}).}
The price rule is the conditional expectation of the gap given the order
flow of the current auction. It forces the projection coefficient
(\texttt{lambda\_of\_zeroProfit}), and independent Gaussian gap and noise
satisfy it (\texttt{zeroProfit\_of\_gaussian}). The continuation value is
the discounted series of expected profits, and its quadratic form and
Bellman equation are proved (\texttt{V\_hasSum}, \texttt{bellman}). No
one-shot deviation is profitable exactly when
\((n+1)r-1=qr^{3/2}(1+(n-1)r)\) (\texttt{oneShot\_iff\_root}), a root
exists in \((1/(n+1),1)\) (\texttt{exists\_root}), and at a root no
adapted square-integrable deviation earns more than the value of the
profile over any finite horizon (\texttt{all\_deviations\_le}).

Limits. A symmetric linear profile and a constant variance ratio \(r\)
are part of the definition of equilibrium. Stationarity is not derived,
and non-stationary equilibria are not excluded. The price rule conditions
on the current flow with the gap as state, not on the whole flow history.
The deviation bound concerns finite partial sums, with the first auction
weighted by one.

\paragraph{Law IV (\texttt{LawIVPriceProcess}, \texttt{LawIVBridge}).}
In a model with period \(h\), the conditional-expectation price rule
gives the discrete impact coefficient (\texttt{lambda\_of\_zeroProfit}).
Along any convergent sequence of stationary discrete filters with
\(h\to0\), \(S-2aV=B^2V^2/\sigma_z^2\) and the impact tends to
\(BV/\sigma_z^2\) (\texttt{filter\_limit}). The variance recursion of the
gap after a deviation is derived from the process, and its limit and the
limit of the payoff are proved (\texttt{Urec\_of\_process},
\texttt{Ustar\_limit}, \texttt{payh\_limit}). A symmetric best response in
slope and capacity implies \(V>2k\), the scalar first-order equation and
the formulas for slope, capacity and profit
(\texttt{equil\_conditions}). For symmetric trading profiles this
equilibrium is equivalent to the one defined in \texttt{LawIVGameLink}
(\texttt{isEquil\_iff}), and it exists if \(S>4ak\), with \(N\ge2\) when
\(a=0\) (\texttt{exists\_priceProcess\_equil}).

Limits. The equilibrium is defined on the limit game. It is not proved
that equilibria of the games with period \(h\) converge to it, and
\texttt{filter\_limit} assumes a convergent sequence. The stationary
variance equation is the textbook update written with the derived impact
coefficient; unlike the deviation recursion, it is not derived from
random variables. Deviations are linear, with nonnegative slope, against
a frozen price rule. No continuous-time filter is constructed.

\paragraph{Joint budget (\texttt{JointBudgetProcess}).}
This is a one-period discrete version of part A of
Theorem~\ref{jt:thm:joint} on a finite probability space. The information
bound follows from nested partitions (\texttt{insider\_bound}), the
revenue cap from the order flow and the state recursion
(\texttt{revenue\_cap}), and the joint floor from solvency
(\texttt{joint\_floor}). Neither a Gaussian law nor linear strategies are
used, and a two-state economy satisfies the hypotheses
(\texttt{Example.nonvacuous}).

Limits. The pricing error is assumed not to fall over the period.
Independence of the noise and the fundamental shock holds by construction
of the product space. Capacity, fixed charges and research cost enter
through the definition of surplus, and the research cost is not linked to
the research precision through a Riccati equation. The joint floor
assumes \(F+\chi R>0\). The limit \(h\to0\) is taken in the revenue-cap
inequality (\texttt{revenue\_cap\_limit}), not in a sequence of economies.
Parts B to E of the theorem are not covered by this file.

\paragraph{Jump floor (\texttt{JumpFloorFinite}).}
On a finite space of histories and dates, the mean posterior variance and
the mean Fisher information are defined from the conditional laws. Two
Cauchy--Schwarz steps and a tangent-line Jensen step give the floor
inequality (\texttt{pairing\_bound}, \texttt{floor\_inequality}), and a
violation of it at a level \(w\) forces \(V>w\)
(\texttt{floor\_of\_violation}).

Limits. The score pairing, the entropy-power bound on the jump term, the
flow bound and the integrated entropy balance remain hypotheses. No jump
process and no entropy power inequality is formalized, so the input of
\texttt{LawIIJumpCore} is narrowed and not removed.

\section{What the remaining modules prove}
\label{lean:sec:index}

Tables~\ref{lean:tab:index} and \ref{lean:tab:multi} give one line for
every module of the two earlier libraries that the comparison in
Section~\ref{lean:sec:scope} does not name, and for the eight multi-file
targets. The lines are taken from the header of each source file and from
its main theorems. Many modules end with numerical instances at the
benchmark calibration of Chapter~\ref{sec:timing}; these are arithmetic
facts about stated rational or real numbers. Several modules formalize
intermediate steps of the analysis behind Chapters~\ref{sec:timing} and
\ref{ch:mechanism-fragility} whose prose derivation is not reproduced in
this monograph. For those, the table records what the kernel has checked
and makes no claim that a statement of the text depends on it.

\begingroup
\small
\setlength{\tabcolsep}{4pt}
\renewcommand{\arraystretch}{1.12}
\begin{longtable}{@{}>{\raggedright\arraybackslash}p{.31\linewidth}>{\raggedright\arraybackslash}p{.65\linewidth}@{}}
\caption{Core and cited single-file modules not named in
Section~\ref{lean:sec:scope}: content in one line.}\label{lean:tab:index}\\
\hline
Module & Content\\
\hline
\endfirsthead
\hline
Module & Content\\
\hline
\endhead
\hline
\endfoot
\multicolumn{2}{@{}l}{\emph{Core library}}\\
\texttt{BenchmarkMismatchBias} & Exact decomposition of an excess return measured against a mismatched benchmark; conditions for a sign reversal; contamination bound.\\
\texttt{BiExpContract} & Variance cancellation identity and two-parameter sufficiency for bi-exponential contracts in a real inner product space.\\
\texttt{CoerciveEnergyBall} & A four-point example in which distinct strategy mixtures have the same observables; \(L^2\) energy bounds linear in the horizon; a geometric series bound.\\
\texttt{CondCrossCov} & Finite example: unconditional orthogonality does not imply conditional orthogonality; a hinge bound that keeps the cross-covariance term.\\
\texttt{ConverseEnvelopeCore} & Square completion and quadratic maximization behind the converse envelope, with the equality cases.\\
\texttt{DgpMatchingGap} & Cauchy--Schwarz lower bounds on a bounded contract budget in terms of Fisher information; Student-\(t\) information ratios.\\
\texttt{DiscreteVilleThermo} & Finite entropy, relative entropy and mutual information identities; the Doob--Ville maximal inequality for nonnegative discrete supermartingales.\\
\texttt{DuncanKailathCausal} & Stationary Lyapunov solution for a diagonal drift and the resulting information rate; uniqueness of the positive root of a quartic.\\
\texttt{EndToEndDiscreteMarket} & A binary fundamental with one binary signal on a four-point probability space: the Bayes price as a conditional expectation and a positive pricing-error floor.\\
\texttt{FiniteHorizonH2} & Algebra of an exponential boundary-layer margin in the horizon: monotonicity, sufficiency equivalences, arithmetic instances.\\
\texttt{FiniteHorizonZeroShift} & Negativity on a region from a uniform bound on a symmetric \(2\times2\) Hessian (Sylvester criterion) and a radial second-derivative bound; the Hessian bounds are hypotheses.\\
\texttt{FullADichotomy} & Deterrence margin duality and a two-branch dichotomy on finite spaces with nonnegative likelihood ratios; a curvature sign change.\\
\texttt{FullChaosJensen} & The hinge bound \(\mathbb E(A+B)_+\le(A+\sqrt{A^2+v})/2\) for centred \(B\) with variance \(v\), with sharpness; subadditivity over orthogonal components.\\
\texttt{G24LegendreCore} & \(G^2\le D(1-D)\) from two covariance projections; the Legendre transform \(g^\ast(\lambda)=(\sqrt{1+\lambda^2}-\lambda)/2\). Used for the duopoly entry bound of Chapter~\ref{sec:strategic}.\\
\texttt{GlobalPhaseBoundary} & Monotonicity, convexity, Lipschitz bound and switching point of the envelope \(\max(G_{\mathrm{vis}}-CK,\,G_{\mathrm{inv}})\); a partition of \(C\ge0\) into regimes.\\
\texttt{H2EllipticalReversal} & Eigenvalue signs of a \(2\times2\) form for \(\beta>0\); an elliptical Student-\(t\) floor formula and numerical comparisons.\\
\texttt{H2GlobalMinimax} & A lower frontier \(\beta_{\min}(\alpha)\) and a bound valid for all real \(\alpha\); bounds for an odd Gaussian test function.\\
\texttt{HeatNonCommute} & For variance-matched Student-\(t\) scores, the additive-Gaussian limit and the scale limit differ; closed-form maximum of the former.\\
\texttt{HockeyStickPhase} & Properties of the hockey-stick divergence on finite spaces and the duality with bounded contracts. Its numerical instances are superseded (Remark~\ref{lean:rem:superseded}).\\
\texttt{KalmanGirsanovQuadBridge} & Rational interval arithmetic with soundness theorems; a Taylor enclosure of the exponential; a shift identity for a discrete Kalman log-likelihood.\\
\texttt{KernelContinuityCore} & Stationary filtering and smoothing identities; exponential Lipschitz bounds; conversion from relative entropy to total variation.\\
\texttt{Lemma34Measure} & A conditional-expectation inequality that separates a profitable zone from a dead zone, over a general finite measure.\\
\texttt{LocalFisherDeterrence} & Dominance of local shading under a rebated penalty; weak duality and threshold attainment on finite spaces.\\
\texttt{MandateSignReversal} & Sign reversal of a mixture of two mandate alphas at an explicit share; pooled fee-slope bias; deflation of a \(t\)-statistic by a design effect.\\
\texttt{MurphyDecomposition} & Algebraic identities of the Murphy decomposition of the Brier score and of the slack \(\mathbb E[(y-q)(1-2q)]\).\\
\texttt{NarrowCBand} & The effective horizon \(T\sigma_z^2/(\sigma_z^2+CT)\): monotonicity and a cost-shift identity; local dominance of a linear term.\\
\texttt{NonGaussianOrderParam} & A feasibility floor for product experiments and its monotonicity. The comparison of floors by kurtosis and the other numerical instances are superseded (Remark~\ref{lean:rem:superseded}).\\
\texttt{NovikovTailBound} & Geometric-tail majorization of a score-variance series; factorial and binomial identities.\\
\texttt{OddMinimaxCeiling} & Even and odd parts of a contract on a symmetric two-point space; optimality of a threshold contract; arithmetic for a bracket.\\
\texttt{OuterRigidityCore} & The perspective tangent deficit identity and the coercivity inequality used in Section~\ref{sec:timing:rigidity}.\\
\texttt{PathGatedDichotomy} & Monotonicity in the dimension and a ceiling for an elliptical bound; decay of a tail term.\\
\texttt{PathGatedFinite} & A shifted Student-\(t\) likelihood ratio is bounded for bounded shifts; the Gaussian one is unbounded.\\
\texttt{PortableKernelInvariance} & A duality lower bound on the expected budget derived from a positive normalized linear functional; a Cauchy--Schwarz equivalence in the horizon.\\
\texttt{PublicChargeCore} & Coefficient identities, square completion and the pathwise cap behind the public charge identity of Section~\ref{sec:timing:charge}.\\
\texttt{PurePDClawback} & Global coercivity of a positive definite quadratic form on \(\mathbb R^2\) with an explicit eigenvalue floor; a quadratic contract that is not coercive.\\
\texttt{SecondOrderPocket} & Second-order expansion of the deviation margin under an exponential tilt on a finite probability space.\\
\texttt{SeriesConsistentCancel} & Demeaning within a series removes a common benchmark exactly, pointwise and in panel regression residuals.\\
\texttt{SingleBondBoundCore} & Residual inequalities, polynomial positivity and a transfer-norm bound that give the lower bound \(0.00352\) for the single-bond problem of Chapter~\ref{sec:timing}, with the enclosures as hypotheses.\\
\texttt{SingleBondBoundSharpCore} & Tightened positivity, transfer-norm and exponential bounds that give the lower bound \(0.00411\) for the same problem, with the enclosures as hypotheses.\\
\texttt{SingleBondBracketCore} & Maximization of the clipping slack, properties of a smooth detector and certified arithmetic for a bracket from \(0.00436\) to \(0.0114\), the upper end under a supplied bound. The three single-bond modules precede the bound of Certificate~5.22, which is not formalized.\\
\texttt{TerminalSpliceCore} & Exponential decay of variance and mean differences; a relative entropy and total variation bound for a terminal splice.\\
\texttt{TightFiniteZCore} & Pathwise domination by a clipped forfeiture and the algebra of a converse bound for finite penalties.\\
\texttt{TripleCrossCov} & Determinant criterion for a \(3\times3\) correlation matrix; a hinge bound that is strictly increasing in the conditional variance.\\
\texttt{VisibleHJBCoercive} & Riccati balance and completed-square identity for a visible control; an energy bound; a numerical ordering of two payoffs.\\
\texttt{WhittleKailathChernoff} & A closed-form Chernoff rate for two decay rates and two-sided bounds on an effective sample size.\\
\texttt{WindowCouplingCore}, \texttt{WindowCouplingV2} & Coupling energy bound, kernel \(L^1\) bounds, a Lipschitz ramp and a two-sided limit statement; the second file supersedes the first.\\
\texttt{ZakaiTheoremCBridge} & A trace identity for stationary Lyapunov equations in finite dimension; optimality of the conditional expectation in mean square (scalar case).\\
\multicolumn{2}{@{}l}{\emph{Cited single-file library}}\\
\texttt{F11ZeroCashTrap} & Ordering of two critical variances from monotonicity of the envelope; a discrete Gr\"onwall lemma and a zero-cash inequality.\\
\texttt{G24SymmetricBound} & A profit bound for two symmetric insiders with flexible capacity, and the entry deterrence it implies at stated parameters.\\
\texttt{G25AffineDensity} & Weighted Cauchy--Schwarz on finite sums; a Bayesian profit ceiling with its equality case.\\
\texttt{LawIIICeilingLimit} & The duopoly rent ratio tends to one as \(\Delta\downarrow0\) given a remainder bound; monotone orbit and unique limit root for \(n=2\).\\
\texttt{LawIIIGeneralN} & The symmetric mixed equilibrium with observed entry for \(N\ge2\) and its normalized expected posterior variance.\\
\texttt{LawIIIMixedLimit} & The same for \(N=2\), with monotonicity and limits in the entry cost.\\
\texttt{LawIIIMonotonicity} & Strict descent \(\pi_{n+1}<\pi_n\) for all \(n\ge1\) and \(q\in(0,1)\), given the root equation; the oligopoly ceiling.\\
\texttt{LawIIIPoisson} & The large-pool limit \(z(1-\tfrac13\ln z)\) of the normalized variance and a unique crossing in \((0.221,0.222)\).\\
\texttt{LawIIISPE} & Sequential entry against simultaneous pure and symmetric mixed entry; existence and uniqueness of the symmetric mixed equilibrium.\\
\end{longtable}
\endgroup

\begin{table}[ht]
\centering
\caption{The eight multi-file targets.}\label{lean:tab:multi}
\small
\begin{tabular}{@{}>{\raggedright\arraybackslash}p{.27\linewidth}>{\raggedright\arraybackslash}p{.69\linewidth}@{}}
\hline
Target & Content\\
\hline
\texttt{Cap} & The six parts of Theorem~CAP as one statement (\texttt{capstone}), each under its explicit parameter hypotheses, assembled from the dependency files.\\
\texttt{KyleEquilibrium} & The \(N\)-step Kyle model: filter step, backward recursion and existence of the linear equilibrium.\\
\texttt{KyleLimit} & The equal-step equilibrium as \(N\to\infty\) and uniqueness of the linear equilibrium.\\
\texttt{Theorem2} & Comparative statics of a closed-form gap function of the scale of noise demand; the Gaussian computation of the closed form is a hypothesis.\\
\texttt{BandThmAKalmanFam} & A parametric family of Gaussian Kalman instances of a discrete profit bound, with the equality case and the limit of vanishing step.\\
\texttt{SpectralGap} & If a convolution identity holds against one law with a first moment, the function is affine; proved with commuting convolutions.\\
\texttt{G2TopoFree}, \texttt{G2TopoSharp} & Fixed-point formulation of a hedging equilibrium: regions on a sphere, a sharp threshold, and the equivalence with a fixed-point premise on a box.\\
\hline
\end{tabular}
\end{table}

{\raggedright
The 28 dependency modules are: covariance algebra and its probabilistic
form (\texttt{Algebra}, \texttt{Probability}, \texttt{Gap}); the
discrete profit bound behind \texttt{BandThmAKalmanFam}
(\texttt{BandThmA}, \texttt{BandThmAStoch}, \texttt{BandThmAKalman},
\texttt{BandThmAKalman2}, \texttt{BandThmALimit}); convolution lemmas
(\texttt{ThmQ}, \texttt{ThmQ0}, \texttt{ThmQFull}, \texttt{ThmQpp}); the
hedging fixed-point chain (\texttt{G2Sandwich}, \texttt{G2Branch},
\texttt{G2Branch2}, \texttt{G2Topo}, \texttt{G2TopoEq}, \texttt{G2TopoN},
\texttt{G2TopoSphere}); the Law~IV chain behind \texttt{Cap}
(\texttt{Base}, \texttt{Phi}, \texttt{Equilibrium}, \texttt{Limit},
\texttt{Lemma3}, \texttt{Staircase}, \texttt{Mandate},
\texttt{MandateUniq}); and the insider's optimality against a linear
price rule in the \(N\)-step Kyle model (\texttt{BackOptimality}).
Two limits apply. Mathlib contains no Brouwer fixed-point theorem, so in
the hedging chain the fixed-point property of a box is a named premise
(\texttt{BrouwerBox}) wherever a general continuous load is treated. The
band and convolution files take their stochastic steps as hypotheses,
except where a concrete Gaussian instance is constructed.\par}

\begin{remark}[superseded numerical instances]\label{lean:rem:superseded}
\sloppy
\texttt{HockeyStickPhase} and \texttt{NonGaussianOrderParam} compile, and
their general theorems are valid as stated. The numerical instances at
the end of both files are superseded. In \texttt{HockeyStickPhase} these
are the transition boundary \texttt{C\_trans} as applied with the
divergence value \(1/8\) and the theorems
\texttt{laplace\_witness\_infeasible},
\texttt{laplace\_witness5\_budget\_above\_floor} and
\texttt{w5\_regime\_I\_point} to \texttt{w5\_regime\_III\_point}. In
\texttt{NonGaussianOrderParam} they are the theorems that use the
constant \texttt{mu\_max\_lap}:
\texttt{laplace\_B\_feas\_gt\_00669},
\texttt{kurtosis\_not\_order\_param\_floor},
\texttt{kurtosis\_not\_order\_param\_witness} and
\texttt{laplace\_terminal\_D0\_infeasible}. They instantiate a
likelihood-ratio bound for a homoscedastic Laplace model that was later
withdrawn. As conditional arithmetic they remain true. They do not
describe the model of this monograph, and no statement in the text cites
either module.
\end{remark}
\endgroup

\section{What is machine-checked and what remains analytic}
\label{lean:sec:scope}

The middle column specifies the scope of each machine check.
The right column records the remaining mathematical obligation.
An analytic argument applies under the hypotheses of its corresponding
theorem. An open extension carries no such conclusion. The 13 modules of
Section~\ref{lean:sec:standalone} and the five files of
Section~\ref{lean:sec:process} are described there and are cited below
only where they bear on a row.

\begingroup
\small
\setlength{\tabcolsep}{3pt}
\renewcommand{\arraystretch}{1.18}
\begin{longtable}{@{}>{\raggedright\arraybackslash}p{.18\linewidth}>{\raggedright\arraybackslash}p{.37\linewidth}>{\raggedright\arraybackslash}p{.39\linewidth}@{}}
\hline
Result & Machine-checked statement or certificate & Analytic proof or limitation\\
\hline
\endhead
\hline
\endfoot
Law I, M &
Lean, \texttt{LawICore}. The 37 theorems cover finite-state utility
maximization and the CARA--Gaussian gain bound. &
The filtration, admissible portfolios, integrability and the right to
refuse a purchase at each date justify the conditional application.\\
Law II, MU &
Lean, \texttt{Law2Six}. Water filling, the sum bound, trace equality
and interior isotropy follow from the stated equilibrium and matrix
inequalities. &
The Gaussian innovation representation and continuous-time entropy
argument supply the matrix inputs for the sharp constant
\((\operatorname{tr}\Sigma^{1/2})^2\).\\
MU, flow bridge &
Lean, \texttt{LawIIFlowBridge}. The 31 public theorems include the
quadratic capacity step under a supplied bound \(\bar Q\). &
Flow clearing and the strategy restrictions justify the input. Stock
clearing alone gives no such implication.\\
Law III, E &
Lean, the Law III modules of the cited library cover profit
monotonicity, entry counts, symmetric mixing, subgame perfection,
Poisson and ceiling limits (Table~\ref{lean:tab:index}). &
Observable entry, the Gaussian continuation game and uniqueness in the
affine Markov class require separate arguments. The Kyle
equilibrium and limit files belong to the multi-file library
(Table~\ref{lean:tab:multi}); see also \texttt{LawIIIGameLink} in
Section~\ref{lean:sec:standalone}. \texttt{LawIIIPriceProcess}
(Section~\ref{lean:sec:process}) derives the root equation from a price
process for stationary symmetric linear profiles.\\
Law II, flow bound &
Lean, \texttt{Lemma10Star}. Minkowski and
Cauchy--Schwarz bound aggregate flow in a Hilbert space. The finite
conditional expectation satisfies the tower law. &
The economic application must identify the informed flows and
justify the conditioning structure.\\
Law IV, envelope &
Lean, \texttt{LawIVCapCore}. The five-slack identity gives the cost bound. For \(V>0\) and \(0<F\le\Phi(V)\), \(V>2k\). &
The innovation theorem and localized It\^o formula give
\(\mathbb E[c_t^2]=\sigma_z^2(\Sigma-2aV)\) in stationarity.\\
Law IV, fold and game &
Lean checks the peak of \(\Phi\), uniqueness of the scalar root,
symmetry, profit \(\Phi/N\), monopoly, free-entry attainment and
\(V_N\downarrow 2k\) (see also \texttt{LawIVGameLink} in
Section~\ref{lean:sec:standalone}). \texttt{LawIVPriceProcess} and
\texttt{LawIVBridge} derive the static equilibrium conditions from a
discrete-time price process (Section~\ref{lean:sec:process}). &
Kalman--Bucy filtering and It\^o square completion verify best-response
optimality over locally square-integrable adapted controls; equilibrium
uniqueness is within stationary linear profiles.\\
Law IV, general profiles &
The deterministic envelope bounds apply to any profile satisfying
their premises. The multi-file target \texttt{Cap} is part of the
build (Table~\ref{lean:tab:multi}). &
Nonlinear deviations are handled by an analytic verification argument
outside Lean (Appendix~\ref{app:law4}); price feedback and
enforceability require control and observation arguments. Scalar uniqueness alone cannot
give uniqueness among arbitrary strategies.\\
Joint budget, part A &
\texttt{JointBudgetCore} checks the algebra.
\texttt{JointBudgetProcess} derives a one-period discrete revenue cap and
joint floor (Section~\ref{lean:sec:process}). &
Stationarity, the link between research cost and precision and the
continuous-time model are not derived in Lean.\\
Jump floor &
\texttt{LawIIJumpCore} checks the deterministic consequences.
\texttt{JumpFloorFinite} assembles the floor inequality on a finite
history space (Section~\ref{lean:sec:process}). &
The score pairing, the entropy-power bound, the flow bound and the
entropy balance are analytic inputs.\\
Order-flow stealth, A &
Lean, \texttt{InvisibleRentCore}. The square deficit, strict
lower-branch improvement and stability identity hold for the
reduced objective. &
The Ornstein--Uhlenbeck filter, admissibility and weak convergence
of controls justify the reduction.\\
Evidence decay and small bonds &
Lean, \texttt{EvidenceDecayCore} and \texttt{SmallBondRegret}.
Relative entropy bounds imply bounds on total variation, required
bonds and regret. &
Girsanov's theorem identifies the likelihood ratio. Martingale
integrability and ergodic averaging justify the divergence bound.\\
Public charge and outer rigidity &
Lean checks the square completion, pathwise cap, expected residual
inequality and perspective tangent deficit. &
It\^o's formula supplies the stochastic identity. Moment bounds
justify taking expectations of its martingale term.\\
Kernel continuity and converse &
Lean checks the conditional inequalities for the observation kernel,
the converse envelope and window coupling (split-budget modules in
\texttt{Fama}, whose prose derivation is omitted here). &
The application requires a predictable kernel, a valid change of
measure and control of the terminal window in the stated limit order.\\
Finite timing and blind spots &
Lean, \texttt{FiniteTimingSeparation}, \texttt{FiniteTimingValue} and
\texttt{BlindSpotMinimax} (auxiliary finite-game modules in
\texttt{Fama}). Finite games admit exact payoff comparisons
and minimax values. &
A continuous-time limit would require a separate approximation and
attainment argument.\\
Discrete evidence and visible control &
Lean checks discrete Doob--Ville bounds and the visible HJB
coefficient and energy inequalities. &
Continuous-time supermartingale construction, admissibility of
feedback controls and HJB verification remain analytic obligations.\\
Disclosure reversal &
Lean, \texttt{ReversalBasic} and \texttt{FV1993}. The checks include
the \(f_1\) core and the one-period bound
\texttt{R\_FV\_case3\_le}. &
Entry at indifference requires a tie convention. A limit of finite
pools need not describe the game with infinitely many potential entrants.\\
Certificate 5.25, interval tiling &
Lean (\texttt{RationalPartitionG3}) proves the rational partition
criterion. The 800 tile records, the exact Python checker and the
outward-rounded interval generator are distributed. From the
distributed generator 35 of the 800 tiles have been regenerated and
are identical to the record. &
The per-tile enclosure premise must hold on each entire tile.
A sign check on stored endpoints cannot establish that premise, and
765 tiles have not been regenerated
(Section~\ref{lean:sec:intervals}).\\
Certificate 5.24, finite horizon &
The distributed numerical certificate records \(H=160\) as the first
certified integer horizon for the stated bound. The check at
\(H=159\) and \(H=160\) has been rerun from the distributed generator. &
The outer upper bound at \(159\) is positive. The test leaves the
sign of the underlying objective there undecided. The inner-region and
tangency items rest on recorded runs.\\
Certificate 5.23, nonlinear localization &
The distributed outward-rounded calculation includes the localization
verifier and its inputs, and has been rerun (20 of 20 boxes pass). &
The filtering estimates justify the remainder majorant. The
certificate applies only within its specified amplitude band.\\
\end{longtable}
\endgroup

\paragraph{Results without a formal counterpart.}
The following results of this edition are proved in prose only and have
no Lean module: the closed form of the rent in incomplete gamma
functions and the rent-descent theorem with dispersed signals
(Theorems~\ref{rd:thm:closed} and~\ref{rd:thm:descent}); parts (C1)
and (C3) of Theorem~\ref{fl:thm:C}; the Hermite form of the linearized
equilibrium operator, the bound on its resolvent and the local
uniqueness theorem (Theorems~\ref{nu:thm:hermite-bidiag},
\ref{nu:thm:upsilon} and~\ref{nu:thm:main}); unimodality of the
oligopoly rents, the phase portrait and the identification theorems of
Appendix~\ref{app:delta_cs} (Remark~\ref{cs:rem:lean}); the results of
Appendix~\ref{app:nongaussian_limits} and the bounds of
Section~\ref{mod:md}; the existence theorem and the entry bounds of
Appendix~\ref{app:hidden_entry} beyond the algebra of
\texttt{HiddenEntryFrontierCore} and \texttt{HiddenEntryRelaxationCore}
(Section~\ref{lean:sec:v38}); and
Appendices~\ref{app:law4}, \ref{app:secret_audit}
and~\ref{app:filter_reg}. No continuous-time object is formalized.

\section{Conditions for applying the formal implications}

\paragraph{Participation and information.}
Put \(\mathcal P_t=\mathcal F_t^{\mathrm{pub}}\).
With date-by-date purchases and the funding and valuation hypotheses
of M, the conditional conclusion is
\[
 \mathbb E[T_t^I|\delta_t|^2\mid\mathcal P_t]
 \ge 2\mathbb E[C_t\mid\mathcal P_t].
\]
Public tolerance permits factoring \(T_t^I\) out on the left.
Replacing the conditional cost by \(C_t\) also requires public cost.
With irreversible exit the available implication is instead
\[
 \mathbb E\int_0^H T_t^I|\delta_t|^2\,dt
 \ge 2\mathbb E\int_0^H C_t\,dt .
\]
For example, gains of \(1/2\) and \(2\) on successive unit intervals
cover a fee of \(1\) per unit time over the contract. The first interval
alone loses \(1/2\). A buyer who forfeits the second interval by
quitting can rationally accept that loss.

\paragraph{Quadratic capacity and limits.}
The step \(\mathbb E[T^2|\delta|^2]\le\bar Q\mathbb E|\delta|^2\)
allows \(\bar Q=\mathbb E T^2\) precisely when
\(\operatorname{Cov}(T^2,|\delta|^2)\le0\), given finite moments.
In two equally likely states with \(T=(1,3)\) and
\(|\delta|=(1,2)\), the two sides under this substitution are
\(18.5\) and \(12.5\). The uniform choice \(\bar Q=9\) works.
For a lower limit in horizon, apply both finite-horizon inequalities
along the same sequence realizing the lower limit of pricing error
and bound the endpoint term there. Separate upper limits cannot
supply that conclusion.

\paragraph{Equality and uniqueness.}
For positive active capacities the capacity-cost decomposition in
Theorem~CAP has deficit
\[
 \sum_i\frac{\lambda_i^2}{T_i}
 -\frac{(\sum_i\lambda_i)^2}{\sum_iT_i}
 =\sum_i T_i\left(\frac{\lambda_i}{T_i}
      -\frac{\sum_j\lambda_j}{\sum_jT_j}\right)^2 .
\]
Equality fixes a common ratio. Thus \(T=(1,2)\) and
\(\lambda=(1,2)\) attain equality. Uniqueness of a scalar root
identifies an equilibrium only after every equilibrium in the
specified class has been shown to satisfy the scalar equation and
the reconstruction has been shown to be unique.

\section{Interval certificates and reproducibility}
\label{lean:sec:intervals}

For Certificate~5.25 let \(I_j=[a_j,b_j]\) and let \(u_j\) be the stored
upper
endpoint. The module \texttt{RationalPartitionG3} contains the theorem
\begin{center}
\texttt{checkChain\_enclosure\_neg\_real},
\end{center}
which separates two implications. Ordered
contiguous tiles with the prescribed endpoints cover
\([9/50,11/50]\). Given the enclosure hypothesis
\[
  \forall j\ \forall x\in I_j,\qquad D(x)\le u_j ,
\]
the strict inequalities \(u_j<0\) give \(D(x)<0\) on the union.
The exact rational checker in the \texttt{lean} directory, run from the
repository root, checks the rational data in
\texttt{verification/\allowbreak g3\_800\_canonical\_tiles.jsonl}.

The programs that compute the enclosures in \texttt{mpmath.iv} are
distributed with this edition for the continuum bound of
Section~\ref{sec:cap-continuum}, Certificates~5.22 to~5.25,
Certificate~\ref{ob:num:bench}, and three of the interval checks of
Chapter~\ref{sec:strategic} (Table~\ref{tab:vt:shipped}); no program is
distributed for the sixteen-interval rational bisection of
\(\pi_1/\pi_2\) in Section~\ref{sec:law3-boundary}, the six constant
orderings of Remark~\ref{cs:rem:constants}, or the ball-arithmetic count
certificates of Appendix~\ref{app:complements}. Their
status differs by certificate.
\begin{itemize}
\item \emph{Section~\ref{sec:cap-continuum}, Certificates~5.22 and 5.23,
  Certificate~\ref{ob:num:bench}, and three checks of
  Chapter~\ref{sec:strategic}.} The generators
  were rerun from the distributed copies and reproduce the recorded
  values: the continuum bound with no undecided cell, the three
  constants of Certificate~5.22, the two-account lower bound
  \(0.0073977\) of Certificate~\ref{ob:num:bench} (computed lower
  endpoint \(0.007399624127\), \(224\)\,s, taking
  Theorem~\ref{ob:thm:main} as given and using a positive-term series
  with explicit geometric remainder for \(\operatorname{erf}\)), all 20
  boxes of Certificate~5.23, and the ratio bound on 16 intervals, the
  Poisson separation on 1,387 cells and the \(i\le40\) enclosure of
  Section~\ref{sec:dr6}. The proportional-cost one-shot bracket of
  Chapter~\ref{sec:strategic} belongs to the distributed generator in
  \texttt{verification/\allowbreak generators/\allowbreak sec4\_4\_scope\_constants}
  and is reported from its recorded run.
\item \emph{Certificate~5.24.} The check at \(H=159\) and \(H=160\)
  (items 1 and 4) was rerun and agrees with the record in all 11
  compared fields. The margin that this check takes as input, and items
  2 and 3 (the Hessian bound over 8,347 boxes and the tangency), rest on
  recorded runs of the original generator and were not rerun from the
  distributed copies.
\item \emph{Certificate~5.25.} The tile reproduction driver in the
  directory
  \texttt{verification/\allowbreak generators/\allowbreak cert5\_25}
  recomputes tiles. In all, 35 distinct tiles have been regenerated
  from the distributed copy and agree with the record field by field,
  apart from the elapsed time: 11 in an earlier sample and 24 in a
  later sample, 12 below tile 438 and 12 above it. The other 765 tiles
  have not been regenerated. The record was produced in two batches
  with different quadrature exponents of the generator. Tiles 0 to 437
  are reproduced with \texttt{te\_comp}\({}=3\) and
  \texttt{te\_hess}\({}=4\), tiles 438 to 799 with
  \texttt{te\_comp}\({}=6\) and \texttt{te\_hess}\({}=8\), and the
  distributed driver now defaults automatically to these per-batch
  exponents (recording \texttt{te\_hess} per tile; rerunning tiles 217,
  575 and 750 under this default matches every non-timing field of the
  record). With
  \texttt{te\_hess}\({}=4\) in the later batch, 22 of the 24 later
  sampled tiles are identical to the record and two (tiles 575 and
  750) differ from it in the last printed digits of one field, the
  smallest Hessian determinant; both pass the test at either value,
  and at the printed precision the values 5, 6 and 8 cannot be told
  apart on these two tiles. The settings of the later batch are
  therefore inferred from the sampled matches and from the defaults of
  the original program: part of the record comes from parallel runs of
  which only the output is preserved. The eight tiles of the earlier
  sample that lie in the later batch were compared at
  \texttt{te\_hess}\({}=8\) on the fields of the Hessian step only. A
  full regeneration with these settings is estimated at about 38.9
  processor hours, by interpolation of the sampled per-tile times on
  one machine, with an uncertainty of perhaps 15 per cent; the elapsed
  times stored in the record sum to 63.0 hours.
\end{itemize}
The reproduction programs reuse the numerical routines of
the original generators under new drivers. They are a second run of the
same method and are not an independent implementation. The programs
certify numerical enclosures. The analytic steps from an enclosure to
the object of a definition are implemented in the programs and are not
proved by them, and no party independent of the author has rerun them.

For Certificate~5.24 the upper endpoint at \(H=159\) is
\(1.03010751307057\times10^{-9}\). For Certificate~5.23 the 20 boxes
cover
\([1.5,2.5]\times10^{-13}\). At the central amplitude the reported
outward bound is
\[
 \begin{aligned}\mathrm{UB}(2\times10^{-13})
 &\le 0.0109828038513762880167850
 \\ &< 0.0109828038513763 .\end{aligned}
\]
The distributed localization verifier evaluates the numerical bound. Its
output and
the Lean inequalities for supplied constants have distinct premises.
Neither extends the localization estimate to arbitrary amplitudes.

\section{The \texttt{FamaV380} library (three cores added in Edition v38.0)}
\label{lean:sec:v38}

Three single-file modules were written for Edition v38.0 and are
registered in \texttt{lakefile.lean} as the fourth Lake library
\texttt{FamaV380} of the 133-module build. Each imports only Mathlib
v4.36.0 under Lean 4.36.0.
\begin{center}
\begin{tabular}{lrrl}
\hline
Module & Lines & Bytes & Statement of the text\\
\hline
\texttt{GapMonotonicityCore} & 361 & 16,121 & Theorem~\ref{jmc:thm:mono}\\
\texttt{ExcessSignCore} & 188 & 7,914 & Theorem~\ref{ld:thm:sign}\\
\texttt{HiddenEntryRelaxationCore} & 186 & 8,078 & Theorem~\ref{hf:thm:floor}\\
\hline
\end{tabular}
\end{center}
The three files contain 46 \texttt{theorem} and \texttt{lemma}
declarations and no \texttt{sorry}, \texttt{admit}, \texttt{axiom} or
\texttt{native\_decide}. An audit file runs \texttt{\#print axioms} on 63
declarations (definitions included), and the union of the reported axioms
is \texttt{propext}, \texttt{Classical.choice} and \texttt{Quot.sound}.
All declarations are in the namespace \texttt{FamaV380}; a textual scan
found no module name and no declaration name in common with the
125 modules of the first three libraries. The files, the audit file and its output are
distributed in \nolinkurl{lean/v380_cores}.

\begin{description}
\item[\texttt{GapMonotonicityCore}.] For the gap equation of
Section~\ref{jmc:sec} as written, with parameters $\alpha^2$,
$q\alpha^2\in[0,1)$ and $\iota=(1-\alpha^2)(V_0-s)$: the bound
$\partial D_N/\partial g\ge(1-1/(2N))\iota/\gamma^2>0$, strict
monotonicity of $D_N$ on the profitable set, and existence and
uniqueness of the root when $2k<V_0-s$. Not formalized: the derivation
of the gap equation from the batch equilibrium, smoothness of the root
in the parameters, and Corollary~\ref{jmc:cor:cs}.
\item[\texttt{ExcessSignCore}.] The algebra of parts (i), (ii), (iii)
and (v) of Theorem~\ref{ld:thm:sign}. The properties of the Riccati
solution $C$ (its sign, strict monotonicity, $1+bC>0$ for $\rho\ge0$,
$1-uC>0$) are hypotheses, and the threshold $\theta_0$ enters as a
comparison whose existence in $\theta$ is not proved. Not formalized:
the expansion and limit of part (iv) and the limit in part (v).
\item[\texttt{HiddenEntryRelaxationCore}.] The relaxation inequality
behind Theorem~\ref{hf:thm:floor}, in dual form: under a hypothesis that
collects the constraints of the relaxed problem, $U\le H(c)/z^2$ for
every multiplier $c\in(-1,0)$, so that the constant $\mathcal H_*$ of
the text is one instance and no maximiser is constructed. The kernel
also proves $H(-0.645)<0.72790$, which gives a price error of at least
one third of prior variance for $z\ge1.045$ (the threshold of the text
is $1.04490$). Not formalized: the probabilistic facts that deliver the
constraints (Lemma~\ref{hf:lem:two}, Proposition~\ref{hf:prop:front} and
the assumptions listed with them), existence of the optimal multiplier,
the identification of the two branches with the piecewise floor, and
its monotonicity.
\end{description}

\section{The \texttt{FamaV390} library (three cores added in Edition v39.0)}
\label{lean:sec:v39}

Three single-file modules were written for Edition v39.0 to
certify finite and algebraic results introduced or corrected in Edition
v38.0. Each imports only Mathlib and was compiled by itself
with Lean 4.36.0 against a built Mathlib v4.36.0. They are registered
in the \texttt{lakefile} of Section~\ref{lean:sec:build} as the fifth
Lake library \texttt{FamaV390} of the 133-module build.
\begin{center}
\begin{tabular}{lrrl}
\hline
Module & Lines & Bytes & Statements of the text\\
\hline
\texttt{RoundTripCertificateCore} & 328 & 14,571 & Proposition~\ref{jbs:prop:path}(d)\\
\texttt{ReversePinskerBinaryCore} & 581 & 25,376 & Thm.~\ref{ld:thm:log}(iii), Lem.~\ref{lv:lem:two}, Prop.~\ref{lv:prop:bin}\\
\texttt{CubicInsiderCapCore} & 104 & 4,200 & Theorem~\ref{ji:thm:limit}\\
\hline
\end{tabular}
\end{center}
The three files contain 53 \texttt{theorem} declarations (50 public and
three \texttt{private}) across 1,013 lines and contain no \texttt{sorry},
\texttt{admit}, \texttt{axiom} or \texttt{native\_decide}. An audit file
(\texttt{AxiomAudit.lean}) runs \texttt{\#print axioms} on all 50 public
declarations (definitions and theorems): 46 use \texttt{propext},
\texttt{Classical.choice} and \texttt{Quot.sound}, three use
\texttt{propext} and \texttt{Quot.sound}, and one uses \texttt{propext}.
All declarations are in the namespace \texttt{FamaV390}, which shares no
module name or declaration name with the other 128 built modules. The files,
\texttt{build.sh}, the audit file and \texttt{axioms.log} are distributed
in \nolinkurl{lean/v390_cores}.

\begingroup
\renewcommand{\_}{\textunderscore\allowbreak}
\sloppy
\begin{description}
\item[\texttt{RoundTripCertificateCore}.] Part~(d) of
Proposition~\ref{jbs:prop:path}: the corrected round-trip certificate,
with main theorems \texttt{roundTrip\_certificate},
\texttt{partial\_nonpos}, \texttt{Q\_nonpos}, \texttt{Q\_neg},
\texttt{necessary\_condition} and \texttt{certificate\_of\_constant}. Under
$c_1\lambda_t/\lambda_{t+1}\le2-\theta_t^2$ with $\lambda_t>0$ and
$q>0$, the one-step storage drop is an exact sum of two squares
(\texttt{dissipation\_identity}), so every finite partial sum of the
round-trip payoff is nonpositive. With $0<q<1$, $c_1=q\alpha^2<1$,
$0<\lambda_t\le\Lambda$, $0<|\theta_t|\le1$ and square-summable orders,
absolute summability of the discounted flow series is proved rather than
assumed (\texttt{summable\_flow}), $\mathcal Q(x)\le0$, and
$\mathcal Q(x)<0$ for every nonzero order sequence (using the hypothesis
$\theta_t\ne0$, which holds on every Bayes consistent path). The
two-date round trip delivers the necessary condition
$c_1\theta_{t+1}^2\lambda_t\le4\lambda_{t+1}$, and constant coefficients
satisfy the certificate automatically. Not formalized: optimality of the
profile orders at fixed capacity (part~(o)), the equivalence between
$\mathcal Q\le0$ and equilibrium against joint order-and-capacity
deviations (part~(n)), and the transition system \eqref{jbs:eq:path}
itself. The tridiagonal recursion and the lot-corner gap certificate of
Section~\ref{igr:sec} are the subject of \texttt{JacobiLotCornerCore}
(Section~\ref{lean:sec:v40}).
\item[\texttt{ReversePinskerBinaryCore}.] Two finite-state information
inequalities of Sections~\ref{ld:sec} and~\ref{lv:sec}
(\texttt{kl\_le\_L\_min\_mul\_chi2}, \texttt{L\_min\_le\_of\_bound},
\texttt{binary\_report\_bound}, \texttt{binary\_report\_eq\_iff}). First,
for two states with prior $(q,1-q)$, $q\in(0,1)$, and any posterior
$(p,1-p)$, $p\in[0,1]$,
$\mathrm{KL}(P\Vert q)\le L(\min(q,1-q))\,\chi^2(P\Vert q)$ with
$L(x)=-(1-x)\log(1-x)/x$, and no smaller constant holds uniformly over
$p\in[0,1]$, because equality is attained at the posterior excluding the
less likely state (Theorem~\ref{ld:thm:log}(iii),
Lemma~\ref{lv:lem:two}). Second, for the symmetric binary report with
posteriors $\tfrac12\pm d$, $d\in(0,\tfrac12]$, and $\tau\ge0$,
$\tau(1-e^{-I(d)})\le2\tau d^2$, with equality when $\tau>0$ if and only
if $d=\tfrac12$ (Proposition~\ref{lv:prop:bin}). Not formalized in this
module: the $n\ge3$ simplex theorem (Theorem~\ref{lv:thm:K}) and the
``equality only if'' uniqueness clause of Lemma~\ref{lv:lem:two} at
interior posteriors, both of which are now proved in
\texttt{ReversePinskerSimplexCore} (Section~\ref{lean:sec:v40}),
and the power-series representation of $I(d)$ (the proof works directly
from the closed-form Kullback--Leibler divergence).
\item[\texttt{CubicInsiderCapCore}.] The finite algebra of the
precise-research limit on the three-state own-forecast closure family in
Theorem~\ref{ji:thm:limit} (\texttt{cubic\_pos\_iff},
\texttt{cubic\_neg}, \texttt{cubic\_succ\_lt}, \texttt{netLim\_eq},
\texttt{scaled\_net\_neg}, \texttt{scaled\_net\_pos}). Taking the stated
limits of revenue per insider ($1/N$ in units of $\sigma\sqrt\Sigma$),
execution share $\xi\to3(N-1)/(4(2N-1))$ and research bill
$\chi\tau\to(N-1)(10N^2-4N+1)/(8N^2(N+1)(2N-1))$ as inputs, the module
proves that net revenue minus the research bill equals
$(-6N^3+22N^2-N+1)/(8N^2(N+1)(2N-1))$, that the cubic numerator equals
$39$, $34$ and $-35$ at $N=2,3,4$, that it is strictly decreasing from
$N=3$ onward and negative for every integer $N\ge4$, and hence that among
integers $N\ge2$ the limiting net payoff on the closure family is
positive if and only if $N\in\{2,3\}$. Not formalized: the derivation of
the three asymptotic limits as $\tau\to\infty$ from the closure root
equation \eqref{ji:eq:c} and Lyapunov system, and the multi-state
equilibria outside the closure family (Section~\ref{igr:sec}).
\end{description}
\endgroup

\section{The \texttt{FamaV400} library (two cores added in Edition v40.0)}
\label{lean:sec:v40}

Two further single-file modules were written for Edition v40.0. They
certify one theorem of Chapter~\ref{sec:law} and the finite and algebraic
content of Section~\ref{igr:sec:rt}, both of which were prose only in Edition v39.0. Each imports only Mathlib and was compiled by
itself with Lean 4.36.0 against a built Mathlib v4.36.0, with no error
and no warning. In the accompanying repository they are registered in
\texttt{lakefile.lean} as the sixth Lake library, \texttt{FamaV400}, so
that one \texttt{lake build} compiles all 133 modules, and continuous
integration runs that build and the axiom audit of these two cores. The
separate compilation is the record reported in this section; the counts
of Section~\ref{lean:sec:build} cover the other 131 modules.
\begin{center}
\begin{tabular}{lrrl}
\hline
Module & Lines & Bytes & Statements of the text\\
\hline
\texttt{ReversePinskerSimplexCore} & 1,067 & 47,440 & Theorem~\ref{lv:thm:K}\\
\texttt{JacobiLotCornerCore} & 1,585 & 70,604 & Thm.~\ref{igr:thm:chain}, \ref{igr:thm:gap}, \ref{igr:thm:lot}, Lem.~\ref{igr:lem:id}, \ref{igr:lem:L}\\
\hline
\end{tabular}
\end{center}
The two files contain 78 \texttt{theorem} declarations (46 public and 32
\texttt{private}) across 2,652 lines and contain no \texttt{sorry},
\texttt{admit}, \texttt{axiom} or \texttt{native\_decide}. An audit file
(\texttt{AxiomAudit.lean}) runs \texttt{\#print axioms} on all 77 public
declarations (definitions, one structure and theorems): each of them
uses \texttt{propext}, \texttt{Classical.choice} and \texttt{Quot.sound}
and no other axiom. The declarations are in the namespaces
\texttt{FamaV400.SimplexPinsker} and \texttt{FamaV400.JacobiLot}, which
share no module name or declaration name with the other 131 modules. The
files, \texttt{build.sh}, the audit file and \texttt{axioms.log} are
distributed in \nolinkurl{lean/v400_cores}. No error in the printed
statements of the text was found during the formalisation.

\begingroup
\renewcommand{\_}{\textunderscore\allowbreak}
\sloppy
\begin{description}
\item[\texttt{ReversePinskerSimplexCore}.] Theorem~\ref{lv:thm:K} for
every finite state space with at least two states
(\texttt{kl\_le\_L\_qmin\_mul\_chi2}, \texttt{kl\_eq\_iff},
\texttt{isLeast\_L\_qmin}). For a prior $q$ with all $q_i>0$ and
$q_{\min}=\min_iq_i$, and every $P$ in the simplex,
$\mathrm{KL}(P\Vert q)\le L(q_{\min})\,\chi^2(P\Vert q)$ with
$L(x)=-(1-x)\log(1-x)/x$; equality holds if and only if $P=q$ or $P$ is
the prior conditioned on the complement of a state of least prior
probability; and $L(q_{\min})$ is the least constant valid for all $P$.
The proof follows the text (a maximiser on the simplex, then two cases)
with two changes: the second-order condition is replaced by a
perturbation that uses strict convexity, and the two-state lemma is
proved in strict form in the interior through the sign of a second
derivative, which gives the equality case. Assumed: nothing beyond the
finite-dimensional statement, with $\log0=0$ as in Mathlib, which agrees
with the convention $0\log0=0$. Not formalized: the verification theorem
(Theorem~\ref{lv:thm:ver}) in which the constant is used, and every
statement of Section~\ref{lv:sec} about the continuous-time research
problem.
\item[\texttt{JacobiLotCornerCore}.] The algebra of
Section~\ref{igr:sec:rt}. Part one is the pivot criterion for a
tridiagonal form and the identity that writes the round-trip form
$\mathcal Q$ in post-trade gap displacements (Theorem~\ref{igr:thm:chain};
\texttt{sum\_term\_eq}, \texttt{Qform\_of\_support}, \texttt{kappa\_eq},
\texttt{hseq\_succ}). For order sequences of finite support,
$\mathcal Q\le0$ for all of them if and only if $h_t>0$ for all $t$
(\texttt{no\_round\_trip\_iff}), with strict negativity for $x\ne0$
(\texttt{Qform\_neg\_of\_hseq\_pos}) and an explicit profitable round
trip at the first $h_t\le0$ (\texttt{exists\_profitable}); and the
certificate \eqref{igr:eq:super} gives $\mathcal Q\le0$, and
$\mathcal Q<0$ for $x\ne0$, for every $x$ whose series converges
(\texttt{Qform\_neg\_of\_certificate}). Part two takes a structure
\texttt{Path} that packages the hypotheses $0<\alpha\le1$, $0<q<1$,
$S>0$, $\iota\ge0$, $\tau>0$, $N\ge1$, $g_0>0$, $z_t>0$, $A_t\ge0$ and
the price, gap, value and first-order equations of
\eqref{jbs:eq:path}, and proves from it Lemma~\ref{igr:lem:id}(a) to (c)
(\texttt{Path.lemma\_a}, \texttt{Path.signs}, \texttt{Path.lemma\_b},
\texttt{Path.four\_kappa}, \texttt{Path.recursion},
\texttt{Path.rr\_ratio}), the equivalence of (G1) to (G4) and its
consequences (Theorem~\ref{igr:thm:gap}; \texttt{Path.G1\_iff\_G2},
\texttt{Path.G2\_iff\_G3}, \texttt{Path.G4},
\texttt{Path.rho\_le\_one\_of\_share},
\texttt{Path.no\_round\_trip\_of\_gap}), the three parts of
Lemma~\ref{igr:lem:L} (\texttt{Lc\_strictly\_decreasing},
\texttt{Lc\_div\_sq\_antitone}, \texttt{Lc\_ge\_of\_le},
\texttt{Lc\_one\_ge}) and the lot-corner theorem at $\iota=0$
(Theorem~\ref{igr:thm:lot}; \texttt{Path.failure\_persists},
\texttt{Path.lot\_rho\_le\_one}, \texttt{Path.lot\_corner}). In
Lemma~\ref{igr:lem:L}(i) the text checks a numerical inequality case by
case for small $N$; the module proves one polynomial inequality in
$\sqrt N$ that is valid for every real $N\ge1$. What the module assumes
and leaves out is the following. Every theorem about paths is
conditional on a \texttt{Path}, and no instance of \texttt{Path} is
constructed: existence of a solution of \eqref{jbs:eq:path}
(Theorem~\ref{ji:thm:exist}) is not formalized. \texttt{Path} omits the
capacity condition, $\upsilon_t>0$ and boundedness of $A_t$, none of
which the lot argument uses. The step from the absence of a profitable
round trip to equilibrium against all orders and capacities
(Proposition~\ref{jbs:prop:path}(n)) is not formalized. The exact test
is proved for finitely supported sequences only; the lot theorem covers
every $x$ whose series converges, and that the series converges for
every $x$ with $\langle x^2\rangle<\infty$ is the boundedness argument of
Proposition~\ref{jbs:prop:path}, which is not formalized.
Proposition~\ref{igr:prop:prim}, the remarks and the numerical results of
Section~\ref{igr:sec} are not covered.
\end{description}
\endgroup
None of the results newly added in Edition v40.0
(Sections~\ref{mru:sec}, \ref{ef:sec} and~\ref{fb:sec}) has a Lean core.
In particular the scalar bound for two or more insiders
(Theorem~\ref{mru:thm:N2}), which is an elementary argument on the same
\texttt{Path} structure, is prose only.

\chapter{Satellite results and open problems}
\label{ch:open-problems}

\section{Satellite results}
\label{sec:satellites}

\subsection{Occupancy and the distribution of mispricing (Theorem \texorpdfstring{Q\('\)}{Q'})}
\label{sec:q}

Consider unbundled lots with separate flow participation for each
lot (UL). Write \(s_n\) for the no-purchase error variance, \(k_n\)
for the flow cost and \(\bar T_n>0\) for the tolerance bound, and let
\(v_{n,t}=\mathbb E[|m_{n,t}|^2\mid\mathcal F_t^{\mathrm{pub}}]\) and
\(v_t=\mathbb E[|m_t|^2\mid\mathcal F_t^{\mathrm{pub}}]\) denote the
lot-level and aggregate public conditional mean squared errors. Under
the lot convention and Theorem~M, a live lot contributes at least
\[
 v_{n,t}\ge F_n,\qquad
 F_n=\min\{s_n,2k_n/\bar T_n\}.
\]
The two terms correspond to no purchase and funded information.
Public orthogonality across unbundled lots therefore gives a pathwise
lower bound on \(v_t\) by the sum of the live marks \(F_n\).

Suppose births form an exogenous stationary marked Poisson process
of rate \(\lambda\), with independent marks \((L,F)\) (lifetime \(L\)
and floor \(F\)) under the
arrival law \(\mathbb P^0\). A lot of age \(s\) contributes \(F\)
exactly when \(s<L\). Thus the stationary sum \(Z\) of live marks
has Laplace transform, for \(u\ge0\),
\[
 \begin{aligned}\mathbb E e^{-uZ}
 &=\exp\left\{-\lambda\int_0^\infty
 \mathbb E^0[\mathbf 1_{\{s<L\}}(1-e^{-uF})]\,ds\right\}
 \\ &=\exp\{-\lambda\mathbb E^0[L(1-e^{-uF})]\}.\end{aligned}
\]
For each fixed \(x\ge0\), ergodicity of the marked input yields
almost surely
\[
 \liminf_{H\to\infty}\frac1H\int_0^H
 \mathbf 1_{\{v_t>x\}}\,dt\ \ge\ \mathbb P(Z>x).
\]
This inference uses no ergodicity assumption on the equilibrium.
For positive marks the upper time fraction of exact efficiency is
at most \(\exp(-\lambda\mathbb E^0 L)\), the probability of no live
lot. With finite moments and positive mean,
\[
 \mathbb EZ=\lambda\mathbb E^0[LF],\qquad
 \frac{\operatorname{Var}Z}{\mathbb EZ}
 =\frac{\mathbb E^0[LF^2]}{\mathbb E^0[LF]}.
\]
At a fixed mark law the rate cancels from the dispersion ratio.
Independent centered measurement error of variance \(\sigma^2\)
adds \(\sigma^2/(\lambda\mathbb E^0[LF])\) to the observed ratio.
Bundled fees can support a loss on one lot from gains on another.
Correlation can invalidate additivity even with separate fees.
Either change breaks the argument for the tail bound.
Three complements are in Appendix~\ref{app:complements}.
Theorem~\ref{cb:thm:occ} gives the mean bound, the identification of
dates of small error with empty dates and two bounds on their frequency
for every stationary arrival process, under a per-lot hurdle.
Theorem~\ref{cb:thm:ff} computes the hurdle for a unit that pays a
fixed fee and moves the price in a static model; it does not vanish as
the unit's wealth grows. Section~\ref{cb:sec:learn} replaces the
constant floor by one that decays as the capital in error learns, under
an assumed sandwich between mispricing and posterior mean
(Theorems~\ref{cb:thm:floor} and~\ref{cb:thm:ceiling}).

\subsection{Renewal arrivals}

In the renewal filtering model, posterior variance satisfies
\(\dot V_t=-\rho V_t^2\) (\(\rho>0\)) between arrivals, and each renewal
arrival adds variance \(s>0\). Let \(T\) be an interarrival time,
\(\lambda=1/\mathbb E T\), and \(c^2=\operatorname{Var}(T)/(\mathbb E T)^2\).
The relevant moment constraint is \(n=\lambda^2\mathbb ET^2=1+c^2\).
At fixed filter parameter \(\rho\), the time-stationary mean Kalman
variance \(m\) satisfies
\[
 m\ \ge\ m_{\mathrm{2pt}}(n,\rho)\ \ge\ m_{1+c^2},
\]
where \(m_{\mathrm{2pt}}(n,\rho)\) is the time-stationary mean of \(V_t\)
under the two-point interarrival law \(T\in\{0,n/\lambda\}\) with weights
\((1-1/n,1/n)\), and \(m_n\) is the unique positive root of
\(\rho m_n=(\lambda/n)\log(1+ns/m_n)\).
The first inequality
uses the gap moment constraint. For the second, grouping zero gaps
into geometric clusters gives a stationarity identity for the
time-changed chain, to which Jensen's inequality applies. The gap
moment matters. Gamma gaps of shape \(0.2\) and two-point laws can
violate the Poisson benchmark at the same arrival rate.

\subsection{Which filters attain the price floor? (Propositions \texorpdfstring{A\(_K\) and B\(_K\)}{A\_K and B\_K})}

In the log-utility model the wealth-weighted mixture of beliefs gives
the pricing measure. For a common observation
\(dY_t=\mu_t\,dt+r\,dB_t\) (\(r>0\)) of a hidden
Ornstein--Uhlenbeck state with mean reversion \(a\), Girsanov's formula
gives the observation drift under that measure as
\(p_t=\sum_i w_{i,t}\widehat m_t^i\), where \(w_{i,t}\) are wealth
shares and \(\widehat m_t^i\) are the individual constant-gain filters
\(d\widehat m_t^i=-a\widehat m_t^i\,dt+k_i(dY_t-\widehat m_t^i\,dt)\).
Let \(\widehat m_t^*\) be the true conditional mean, \(P^*\)
its stationary mean squared error and \(k^*=P^*/r^2\) the optimal
Kalman gain. Orthogonality gives
\[
 \mathbb E|\mu_t-p_t|^2=P^*+S_t,\qquad
 S_t=\mathbb E|\widehat m_t^*-p_t|^2 .
\]
For a selected stable gain \(k_b>-a\), the stationary excess is
\[
 \mathrm{Err}_b-P^*
 =\frac{r^2(k_b-k^*)^2}{2(a+k_b)} .
\]
Indeed the filter difference has decay rate \(a+k_b>0\) and innovation
coefficient \(r(k_b-k^*)\). Its stationary second moment solves the
scalar variance balance.

Under the finite-population selection and uniform integrability
hypotheses, the limiting loss equals \(P^*\) precisely when the
population contains the optimal gain. With a unique best misspecified
gain it converges to \(\mathrm{Err}_b\). At a given loss level the
equation for the gain is quadratic, so at most two distinct gains can
tie. In the two-minimizer case the positive error gap persists even
when neither model wins permanently.

\subsection{The participation rule at entry (Theorem R)}

In a price-taking entry model where an informed participant pays a
positive information fee, omitting the option to hold the market index
for free admits an efficient region with nonempty interior (the buyer
stays to avoid forfeiting risk-premium exposure). Allowing a free
outside holding of the market index restores the no-trade participation
constraint and rules out a fully revealing equilibrium at positive
information cost.
Theorem~E of Chapter~\ref{sec:strategic} instead prices a strategic
research decision at birth with publicly observed entry. Its one-insider
conclusion concerns that continuation game; transferring it to
competitive asset-allocation models requires matching both the outside
portfolio option and the entry observability assumption.

\subsection{Non-uniqueness of the price function with several assets}

The price function of a noisy rational expectations economy need not be
unique. In the multi-asset economy with contingent claims of
\citet{chabakauri2022} there is, besides the continuous equilibrium, a
continuum of discontinuous partially revealing equilibria with linear
cuts, under a sign condition on the noise covariance
(Theorem~\ref{ha:thm:cut}) and for every noise covariance at high
precision (Theorem~\ref{ha:thm:cutlarge}); no equilibrium is fully
revealing (Theorem~\ref{ha:thm:fr}). The construction extends that of
\citet{palvolgyiventer2015} for one asset. Statements and proofs are in
Section~\ref{ha:app:ree}.

\subsection{Complements on capacity, Law~II and several assets}

Appendix~\ref{app:complements} proves the following. With privately
adapted capacity and a two-state fundamental the least pricing-error
variance at net profit $F$ is $C_WF^2/\ln(1/F)$ to leading order
(Theorem~\ref{ca:thm:tele}), with a lower bound of the same order for a
symmetric chain (Theorem~\ref{ca:thm:Nstate}); for the Gaussian
fundamental there are floors in restricted classes and a public-clock
profile of order $F$ (Theorems~\ref{ca:thm:thr}
to~\ref{ca:thm:clock}). Under a capacity ceiling $B$ the least average
variance at a funded profit approaches the uncapped frontier at the rate
$B^{-1/2}$, with explicit constant and boundary layer
(Theorems~\ref{ca:thm:ceiling} and~\ref{ca:thm:layer}). With publicly
observed capacities the continuation equilibrium is unique, the best
response is global for $a=0$, and for two insiders the symmetric
equilibrium is the only one with both active
(Theorems~\ref{ca:thm:cont} and~\ref{ca:thm:obs}). The uncertainty
relation of Law~II holds for a scalar Ornstein--Uhlenbeck state under
causal feedback without filter regularity (Theorem~\ref{ca:thm:ent}).
Welfare thresholds at the fold and conditions for contagion across
assets are in Sections~\ref{ca:sec:welfare} and~\ref{ca:sec:multi}
(Theorems~\ref{ca:thm:planner} and~\ref{ca:thm:synergy},
Corollary~\ref{ca:cor:three}).

\subsection{Continuous cuts, policy iteration, learning and a sanction ceiling}

The following results are proved in Appendix~\ref{app:complements}.

\emph{Continuous cuts.} In the multi-asset economy of
Section~\ref{ha:app:ree} the necessary and the sufficient condition for
continuous cuts coincide, up to the boundary case, when the gap function
is quasi-convex and a derivative condition holds
(Proposition~\ref{cb:prop:qc}), and at low precision the sign of the
minimum of an explicit limit function decides both directions
(Proposition~\ref{cb:prop:diffuse}).

\emph{Policy iteration in the Kyle model.} In the $N$-auction model of
\citet{kyle1985} the map from a trading policy to the insider's best
response has exactly $2^N$ fixed points, one for each sign pattern, and
the equilibrium is the only one that satisfies the second-order
conditions (Proposition~\ref{cb:prop:fp}). The characteristic
polynomial of the Jacobian at a fixed point is a product of scalar
transfer factors (Theorem~\ref{cb:thm:det}). If no run of positive
signs is longer than $25$, the number of unstable directions equals the
number of adjacent pairs of positive signs, for every $N$; this count is
computer-assisted, and it fails for a word with runs of length $26$ at
$N=81$ (Theorem~\ref{cb:thm:count},
Certificates~\ref{cb:cert:circle} and~\ref{cb:cert:witness}).
Instability at the equilibrium for $N\ge3$ is due to
\citet{cetinlarsen2024}.

\emph{Variance deflation.} In the economy of
Chapter~\ref{sec:timing} a deviation that does not raise the causal
conditional variance cannot pay, in the class of strategies whose
conditional variance has no martingale part, while a deviation that
lowers the smoothing variance can pay and leave the order flow a
Brownian motion (Theorem~\ref{cb:thm:causal},
Corollary~\ref{cb:cor:deflation}).

\emph{Error time.} The expected time that a market learning from its
own record spends in error is at most $2L/k+O(1)$ for a prior with
window mass $e^{-L}$ and decoys on one side, with a sharp constant; it
is infinite for a one-point window under strong feedback
(Theorems~\ref{cb:thm:decoy} and~\ref{cb:thm:inf}).

\emph{A first-order sanction ceiling.} The caps at which one bounded
sanction deters every bounded odd direction at first order are given by
a one-dimensional criterion; at the benchmark the smallest is about
$226.13$, a floating-point value (Theorem~\ref{cb:thm:ceil}, Numerical
result~\ref{cb:num:zstar}).

\section{What is not claimed}
\label{sec:notclaimed}

\begin{itemize}
\item The four laws give conditional inequalities. They supply no
estimate of the actual efficiency fraction \(\varphi\), the population
mean squared error or the distance of a traded price from its floor.
Tests of these bounds also test the valuation model and the measurement
of information costs.
\item The impossibility of fully informative competitive prices with
costly information is due to \citet{grossmanstiglitz1980}. The
wealth-weighted log price and the CRRA power-mean price are established
pricing rules. The filtering calculation concerns the error of the
resulting price.
\item The Gaussian constant \((\operatorname{tr}\Sigma^{1/2})^2\)
cannot generally be replaced by \(d\,\operatorname{tr}\Sigma\).
A variance-only extension to arbitrary non-Gaussian innovations fails.
Chapter~\ref{ch:jumps-marks} gives an entropy-power extension for
independent compound Poisson jumps; a general non-Gaussian extension
remains open.
\item The observable-entry result does not carry over to hidden
entry. Appendix~\ref{app:hidden_entry} gives bounds valid for every
hidden-entry equilibrium, existence in a capped strategy class and,
for one potential insider and a single auction, existence without a
cap; it gives no equilibrium in unrestricted strategies for two or more
potential insiders or for more than one auction, and no limit of the
price error. Existence in a pure equilibrium class leaves room for
symmetric mixed equilibria.
\item No uniqueness of the linear equilibrium among all strategies is
asserted. In the one-shot game uniqueness is proved to first order and
in an explicit ball of a weighted \(C^2\) norm, of radius of order
\(10^{-6}\) for every \(n\) (Theorem~\ref{nu:thm:main}) and, by a
computer-assisted estimate, of radius \(0.10\) for \(n=1\) down to
\(0.0026\) for \(n=10\) (Theorem~\ref{mr:thm:radii}); in the dynamic game it is
proved in the affine Markov class, in the class of
Proposition~\ref{nu:thm:levy-cramer}, and, for one insider, among smooth
Markov pricing rules that support a classical value function in
continuous time (Theorem~\ref{dn:thm:unique}) and in three discrete-time
classes (Section~\ref{dn:sec:dt}).
\item No uniform floor without exclusivity, unbounded CRRA violation
factor or unrestricted optimum over adaptive capacities is asserted.
A fixed positive spending requirement and a bound uniform as spending
vanishes are distinct statements. The Law~IV profile is an equilibrium
against all adapted order rates only when capacity is committed
(Appendix~\ref{app:law4}).
\item Rent descent under imperfectly correlated signals is a theorem
for the continuous-time values and for sufficiently small \(\Delta\)
(Theorem~\ref{rd:thm:descent}, Corollary~\ref{rd:cor:cons}); at a given
\(\Delta>0\) it rests, like the corner crossover
(Chapter~\ref{ch:beyond-linear}), on numerical solutions on the stated
grids. The same holds for the dynamic binary and heavy-tailed
multi-insider comparisons (Chapter~\ref{ch:nongaussian}). For the binary
game the analytic statements are the information bound of
Corollary~\ref{br:cor:pif}, the conditional bounds of
Corollaries~\ref{br:cor:rate} and~\ref{bd:cor:A}, and the expansion of
the incentive of profiles with a constant signal size
(Theorem~\ref{bd:thm:B}); the rate \(\Delta^{1/3}\) of the duopoly rent
of an equilibrium is a formal expansion (Formal
result~\ref{ba:res:main}).
\item For one insider and a non-Gaussian value, the continuous-time
rent and error are limits of approximate equilibria with exact pricing
(Theorem~\ref{n1:thm:main}). They are not shown to be limits of exact
discrete equilibria as $\Delta\downarrow0$; for a Gaussian noise trade,
exact discrete existence is proved only for the binary value in one
auction at any belief and in two auctions with a first-auction position
limit (Theorems~\ref{be:thm:last} and~\ref{be:thm:two}), while for
finitely supported laws and noise trades over finitely many auctions
existence in mixed strategies is due to \citet{kuhnlorenz2025}.
\item For the single-bond problem with a secret audit date the limit of
the deterrence gain is shown to exist; its value is not computed for
any positive bond. The one-sided transfer of
Theorem~\ref{tk:thm:main} has a constant of order one at the benchmark
(floating point), but no finite-horizon value of the single-bond
problem has been computed to which it could be applied, and the
finite-horizon certificates of Chapter~\ref{sec:timing} concern one
sanction and causal linear deviations and are not transferred
(Remark~\ref{tk:rem:scope}). The best lower bound on the limit at the
benchmark, $0.0073977$ from the two-account bond of
Theorem~\ref{ob:thm:main}, is certified by enclosing the inputs of that
theorem in outward-rounded interval arithmetic
(Certificate~\ref{ob:num:bench}, taking Theorem~\ref{ob:thm:main} as
given), narrowing the certified bracket $[0.0048387,0.0109828]$ of
Certificate~5.22 to $[0.0073977,0.0109828]$
(Remark~\ref{ob:rem:status}). The first-order law of
Theorem~\ref{ha:thm:unif} gives a slope at zero sanction and no bound
at a fixed positive sanction.
\item The tick-size arm of Chapter~\ref{ch:prereg} does not test a
theorem directly: Corollary~\ref{cs:cor:tick} reaches it through two
assumptions. Neither arm has been run.
\item Priority is claimed to our knowledge only, and only where a
targeted literature search was made; the introduction lists the
searches and what each found. No separate search was made for the
improved binary duopoly exponent, the exact discrete one- and
two-auction binary results, the sharpened transfer constant, or the
complements other than the multi-asset equilibria and the count law for
policy iteration. No priority is claimed for them. The regularity
theorem of Appendix~\ref{app:filter_reg} is a verification inside a
classical theory \citep{pardoux1979,rozovskylototsky2018}, and the
Gaussian-convolution filter for a linear system with a non-Gaussian
initial law follows \citet{makowski1986}; neither is claimed as new
general filtering theory.
\end{itemize}

\section{Open problems in order of priority}
\label{sec:openlist}

The list is grouped by law. Each item names the place where the partial
result and the exact status are stated.

\paragraph{Laws I and II and the filtering bounds.}
\begin{enumerate}
\item \emph{Scope of the continuous-time converse.}
Establish domination for the full admissible strategy class or
construct a counterexample. In particular, characterize time-varying
couplings with zero relative entropy against pure noise and smooth drift
perturbations with equal quadratic variation, and determine when a bound
on expected variance can replace a pathwise cap.
\item \emph{Filter regularity.}
For a scalar Ornstein--Uhlenbeck state the expected-value relation of
Law~II needs no regular filter under causal feedback
(Theorem~\ref{ca:thm:ent}); the pathwise balance and the vector case
do.
The regular filter assumption is proved in three cases: for linear
channels with constant loadings and compound Poisson jumps
(Section~\ref{sec:filter-regularity}); for bounded nonlinear channels
with a Brownian state component (Theorems~\ref{fr1:T:reg}
and~\ref{fr1:T:bal}); and for the linear response
$\mathsf T_t(\mu_t-p_t)$ with a history-dependent and possibly
unbounded loading, for a scalar linear state whose diffusion
coefficient may vanish and an initial law $\Gamma_0*N(0,v_0)$ with
$v_0>0$ and $\Gamma_0$ of Gaussian tails
(Theorems~\ref{lf:T:rep}, \ref{lf:T:reg} and~\ref{lf:T:exp}). The
closed loop in which the price is the conditional mean exists for a
bounded loading and a Gaussian prior
(Proposition~\ref{lf:P:loop}). For Lipschitz rules of linear growth
without jumps, closed loops exist unconditionally for every reaction
delay $\tau>0$ (Theorem~\ref{rc:thm:delay}), and first-order regularity
(absolutely continuous density, finite entropy, sharp Fisher bound
$\mathbb E J_t\le1/\gamma_t$ and floor $\mathbb E V_t\ge\gamma_t$) holds
in every closed loop (Theorem~\ref{rc:thm:fisher}). The full second-order
clauses (R3)--(R7) and the pathwise entropy balance remain open for
unbounded nonlinear rules (including kinks; Remark~\ref{rc:rem:status}),
for the sum of a linear and a bounded nonlinear channel, for a
history-dependent loading combined with jumps, for nonlinear channels
with jumps or zero diffusion, for state-dependent volatility, for
infinite-activity jumps, for a history-dependent loading with a mixing
law $\Gamma_0$ that has only a finite second moment, for initial laws
without a Gaussian factor and for the vector case. Existence of the
closed loop with the Bayesian price at zero delay ($\tau=0$) is open for
unbounded loadings, for non-Gaussian priors and for nonlinear rules when
$a>0$ (Remarks~\ref{fr1:R:strategic}, \ref{fr1:R:scope6},
\ref{lf:R:scope} and~\ref{rc:rem:tau0}).
\item \emph{Remainders and joint costs.}
Bound the nonlinear remainder in the Kushner--Stratonovich equation at
finite amplitudes outside the certified boxes. For correlated lots,
derive a lower bound that incorporates joint production costs.
\item \emph{Jumps.} A noise floor for non-Gaussian innovations beyond
independent compound Poisson jumps, sharpness of the jump floor at a
fixed rate, and jumps triggered by trading
(Chapter~\ref{ch:jumps-marks}).
\end{enumerate}

\paragraph{Law III.}
\begin{enumerate}[resume]
\item \emph{Uniqueness in the one-shot game.}
Global uniqueness for \(n\ge2\): symmetric equilibria outside the balls
of Theorems~\ref{nu:thm:main} and~\ref{mr:thm:radii}, including nearby ones in weaker norms and
ones with polynomial growth, and asymmetric and mixed equilibria. Among symmetric equilibria with nonzero noise-trader loss, global
uniqueness is equivalent to the moment inequality \eqref{mt:eq:target}
(Corollary~\ref{mt:cor:equiv}), which is not proved; a second use of
optimality that bounds the scale of the aggregate order is missing
(Proposition~\ref{mt:prop:noclose}, Remark~\ref{mt:rem:gap}), and
monotonicity of Borel symmetric equilibrium strategies is open
(Proposition~\ref{mt:prop:rp}). An interval-arithmetic version of the
radii of Theorem~\ref{mr:thm:radii}, a radius of order \(10^{-1}\) for
\(n\ge2\), a two-point Lipschitz estimate on the larger ball, the affine extension
(Remark~\ref{nu:cor:affine-ext}) and first-order differentiability of
the equilibrium map in \(L^2(\gamma)\) (Remark~\ref{nu:rem:tail}) are
also open (Section~\ref{nu:sec:numerics}).
\item \emph{Uniqueness in the dynamic game.}
Uniqueness in Theorem~U among nonlinear or history-dependent strategies
is open for every \(n\ge1\) outside the affine Markov class, the class of
Proposition~\ref{nu:thm:levy-cramer} and, for \(n=1\), the three classes
of Section~\ref{dn:sec:dt}. For \(n=1\) the remaining gap is reduced to two
questions (Section~\ref{dn:sec:obstruction}): whether a regression function
identifies the prior when the order is nonlinear in the value, and whether
the first-order system \eqref{dn:eq:E1} has solutions with a nonlinear
coordinate of the value and a nonlinear public component. In continuous
time with one insider the linear rule is the only smooth Markov pricing
rule that supports a classical value function
(Theorem~\ref{dn:thm:unique}); pricing rules that depend on the path of the
order flow, value functions that are not classical solutions, and every
statement for \(n\ge2\) are open. Non-exponential lifetimes and a closed form for the window
\(\hat\Delta(k)\) remain open (Chapter~\ref{sec:strategic}).
\item \emph{Hidden entry.}
Existence of an equilibrium in unrestricted strategies when the dealer
infers participation from orders, for two or more potential insiders
and for more than one auction; for one potential insider and a single
auction, where existence at each entry probability is
Theorem~\ref{hu:thm:one}, an equilibrium at a prescribed cost and
square integrability of the orders; limits of the capped equilibria of
Theorem~\ref{dh2:thm:exist} as the caps are removed; existence and value
of the limit of the price error and of the entry probability as
\(\Delta\to0\), for which only a band is proved; the comparison with
observable mixed entry outside the regions where it is settled;
asymmetric equilibria, for which the floor is now \(L_*\) of
Theorem~\ref{hf:thm:floor} and the question whether the error exceeds
\(\tfrac13\) at costs \(z<1.0449\) is undecided; sharpness of the floors
\(L_*\) and \(L_N\) (Corollary~\ref{hu:cor:floor}; the Poisson value
\(L_\infty(1)>0.611\) is certified in Certificate~\ref{hf:cert:poisson}),
and an upper end of the band of Theorem~\ref{hu:thm:band} that stays
away from one at costs \(z\ge0.75\)
(Section~\ref{he:sec:status}).
\item \emph{Rent descent in discrete time.}
\(\pi_n(\rho,\Delta)>\pi_{n+1}(\rho,\Delta)\) for every \(\Delta>0\),
\(\rho\in(0,1)\) and \(n\ge1\); a lower bound on the threshold
\(\Delta_0(N,\rho)\) below which it is proved; the scaling near the
corner \(\rho\to1\), \(\Delta\to0\); monotonicity of the
lifetime-weighted error in \(n\); mixed entry with dispersed signals
(Section~\ref{rd:sec:scope}).
\item \emph{Non-Gaussian values.}
Existence of an exact discrete equilibrium with one insider for a
general non-Gaussian law, and for the binary law on three or more
auctions, on the infinite horizon or on two auctions without a
first-auction position limit (reduced to \textup{(O1)}--\textup{(O3)} of
Remark~\ref{be:rem:obst}), together with convergence of exact discrete
equilibria to the continuous-time equilibrium as $\Delta\downarrow0$
(Sections~\ref{n1:sec:exact} and~\ref{be:sec:exact}); the
verification of Theorem~\ref{ng:thm:ct} for laws of infinite variance.
For the binary game: existence of the symmetric Markov equilibrium with
\(n\ge2\); the hypotheses of Theorems~\ref{br:thm:main}
and~\ref{bd:thm:A} for an arbitrary equilibrium; and a proof, for
equilibria, of the rate \(\Delta^{1/3}\) and of the constant of Formal
result~\ref{ba:res:main}. The fourth-order balance behind that rate is
proved for profiles with a constant signal size
(Theorem~\ref{bd:thm:B}); the open step to equilibria is the
linear-response estimate of Proposition~\ref{bd:prop:reduction},
together with a matching lower bound on the rent
(Sections~\ref{ng:sec:duopoly-rate} and~\ref{bd:sec:open}). The infimum of \(\phi^*\) at a
given rent factor \(\kappa^2<\tfrac35\), the infimum of \(\kappa\) at
given kurtosis and bounds without symmetry (Section~\ref{mod:md}).
\item \emph{The auction interval.}
The sign of the effect of a longer interval in the two cases of
duplication that Theorem~\ref{cs:thm:cs} leaves unsigned; a proof by
hand of the two orderings of constants that are interval-certified
(Remark~\ref{cs:rem:constants}); the case of a scheduled announcement
(Section~\ref{cs:sec:open}).
\item \emph{Tick size as a primitive.} The friction parameter of
Law~III is the auction interval. An equilibrium model of the one-lot
economy with a discrete price grid is missing; without it the tick-size
arm of Chapter~\ref{ch:prereg} rests on a bridge assumption
(Assumptions~\ref{cs:ass:clock} and~\ref{cs:ass:tax}), and the two
bridges differ in sign on thick sole-insider markets
(Corollary~\ref{cs:cor:tick}).
\end{enumerate}

\paragraph{Law IV and the joint budget.}
\begin{enumerate}[resume]
\item \emph{Capacity that is not committed.}
With committed capacity the Law~IV profile is optimal against all
adapted order rates (Appendix~\ref{app:law4}). With capacity rented on
demand the best response to a linear price rule is a barrier policy
(Theorem~\ref{la:thm:br}), so the linear profile is not an equilibrium;
the equilibrium that pairs the barrier policy with its own Bayesian
price is not constructed, and the largest sustainable charge
\(\mathfrak F\) is located only in
\([F_c(2k/\pi),\sigma_z\sqrt\Sigma]\) (Theorem~\ref{la:thm:univ}; the
collapse bound holds without filter regularity for all rules of linear
growth and unconditionally at any delay \(\tau>0\),
Theorems~\ref{rc:thm:univ} and~\ref{rc:thm:delay}). Closed loops without
reaction delay exist and are unique in law for bounded Lipschitz rules,
and with public price history for rules of linear growth
(Theorem~\ref{tz:thm:loop}); whether the order flow of such a loop is a
functional of the driving noises, and whether the loop is strict for
rules of linear growth, are open (Remark~\ref{tz:rem:open}).
\(F_c(k/3)\) is a ceiling for threshold profiles to
second order in \(a\) (Numerical result~\ref{rc:num:kappa}), and the
computations at \(a=\tfrac14\) put the threshold surplus above it in
all eleven runs of a mesh, domain, seed and time-step study, pooling to
\(0.56006\) (s.e.\ \(0.00002\)) against \(0.55848\) (Numerical
result~\ref{tz:num:mesh}). A scan in \(a\) at the same rent puts the
sign change of the gap near \(a_*\approx0.15\) to \(0.16\), with the
third digit depending on the extrapolation in the time step (Numerical
result~\ref{fb:num:astar}). Open: an interval certificate or a proof for
the excess, a proof that the gap has one zero, the dependence of \(a_*\)
on \(k\), and a mechanism. Under privately
adapted capacity with Bayesian pricing there is no positive floor across
all adapted profiles: for a two-state fundamental the least variance at
profit \(F\) is \(C_WF^2/\ln(1/F)\) to leading order
(Theorem~\ref{ca:thm:tele}), while for the Gaussian fundamental with
\(a>0\) public schedules of Gaussian linear bursts achieve
\(V=F/\ell_G+O(F^2)\), which is optimal in both the Gaussian linear and
deterministic-shape classes (Theorems~\ref{gf:thm:zero}
and~\ref{gf:thm:rigid}). The public schedule is not needed for this
rate (Theorem~\ref{cl:thm:clockless}), and with private randomisation
no bound \(V\ge c_{\mathrm{lo}}F\) holds for any \(a\ge0\): mirror and
push decoy profiles attain \(V\le CF/\sqrt{\ln(1/F)}\)
(Corollary~\ref{cl:cor:o2}) and \(V\le CF/\ln(1/F)\) for all \(a\ge0\)
(Corollary~\ref{df:cor:log}, matching the lower bound of
Proposition~\ref{df:prop:family} for deterministic push schedules), while
no decoy or burst profile with silent mispriced states is an equilibrium
of the capacity game and every rational-coin equilibrium of the push
decoy has negative profit (Corollary~\ref{df:cor:silent},
Theorem~\ref{df:thm:coin}). The negative sign belongs to the restricted
coin game. With all strategies allowed, every price rule leaves the
trader a positive payoff, every equilibrium with a price rule that is
square integrable on Brownian paths earns at least \(F_c(2k/\pi)\), no
stationary equilibrium has a constant-impact linear price, and the
equilibrium floor is reduced to a statement about profiles and proved
under bounds on public co-movement ratios
(Theorems~\ref{ef:thm:centred}, \ref{ef:thm:pos} and~\ref{ef:thm:comove},
Corollaries~\ref{ef:cor:linear} and~\ref{ef:cor:reduce}).
Open: the lower bound \(V\ge cF/\ln(1/F)\) (or \(cF/\ln^m(1/F)\)) for all
privately adapted profiles with a Gaussian fundamental
(Remark~\ref{df:rem:missing}, Section~\ref{df:sec:open}); whether the
capacity game on demand has any equilibrium for a Gaussian fundamental,
whether the supremum of the surplus over centred profiles is attained,
and whether a surplus bounded away from zero forces a variance bounded
away from zero (Section~\ref{ef:sec:open}); a positive floor for
memoryless rules \(x_t=\varphi(e_t)\), now reduced to a bound on the
dispersion of the conditional impact (Section~\ref{cl:sec:open},
Corollary~\ref{ef:cor:memoryless}); and a matching
construction for a symmetric chain with more than two states
(Theorem~\ref{ca:thm:Nstate}).
Open as well: equilibria outside the stationary linear class,
\(\mathcal F_0\)-measurable schedules with uncountably many values, the
equilibrium statement for a non-Gaussian martingale fundamental
(Section~\ref{ad:sec:scope}), unbounded adapted intensity and contingent
capacity jointly, the exact frontier with a finite adjustment or
switching cost (Chapter~\ref{ch:dynamic-capacity}), and the restrictions
that permit equilibrium with correlated trading clocks.
\item \emph{The continuum bound.}
Theorem~\ref{fr2:T:sharp} settles the concave storage certificate with
fixed entropy coefficient \(\sigma_z^2/B\) on the kinked range
\(\beta>\sqrt{1-\theta}\) for all \(\theta\in[0,1)\), proving existence
up to \(\beta^\dagger(\theta)\) and nonexistence above it. Open: the
tail inequality with a larger free entropy coefficient for
\(\beta>\beta^\dagger(\theta)\) (Proposition~\ref{fr2:P:free},
Remark~\ref{fr2:R:tail}); a concave storage construction in the
unkinked range \(\beta\le\sqrt{1-\theta}\) (where \(\mathsf H_B\) is
already concave); and the extension from a deterministic variance path
to a stochastic posterior (Section~\ref{sec:cap-continuum}).
The rate at which the capped frontier approaches the uncapped one is
known (Theorems~\ref{ca:thm:ceiling} and~\ref{ca:thm:layer}); the
switching points at a finite ceiling are not.
\item \emph{The joint floor.}
Is the joint floor bounded by
\(y_\star(V_{\mathrm I}+V_{\mathrm{IV}})\), with \(y_\star\) the
constant of Theorem~\ref{fl:thm:C}, for a mean-reverting fundamental
(\(a>0\)) or for batch auctions? The bound is proved for \(a=0\) and
continuous trading only. Sharpness of the bound of
Theorem~\ref{fl:thm:A} when the prior error exceeds the long-run error,
and the bound (E3) of Theorem~\ref{fl:thm:E} in the lifetime-weighted
error of the baseline convention are open (Section~\ref{fl:sec:scope}).
For the solved batch equilibrium of Sections~\ref{mod:jbs}
and~\ref{jmc:sec} (where Theorem~\ref{jmc:thm:mono} proves monotonicity
and uniqueness of the trading gap root, Propositions~\ref{jmc:prop:vendor}
and~\ref{jmc:prop:open} treat competing vendors and open desks, and
Theorem~\ref{jmc:thm:limit} treats private own desks in frequent
batches): analytical uniqueness of the club's report choice and entry
count, analytical existence of own-desk
equilibria, and equilibria outside the symmetric linear Markov class.
For the unseasoned transition system that contains the deadline lot,
existence at a given report quality is Theorem~\ref{ji:thm:exist},
a solution is an equilibrium if and only if the tridiagonal round-trip
recursion of Theorem~\ref{igr:thm:chain} stays positive, and every
solution in the lot corner (\(\Sigma=s=0\)) satisfies the gap certificate
and, with the capacity condition, is an equilibrium at every capacity rent
(Theorems~\ref{igr:thm:gap} and~\ref{igr:thm:lot}). For a moving
fundamental with two or more insiders the scalar bound
\(\kappa_t\le\frac14\) holds on every solution, so every solution with the capacity condition is an
equilibrium at every capacity rent and an equilibrium exists if and only
if \(\bar\gamma^0>2k\) (Theorem~\ref{mru:thm:N2},
Corollary~\ref{mru:cor:exist}). With one insider the gap certificate is
false on computed solutions when \(\iota>0\) (Numerical
result~\ref{mru:num:G1}), and the scalar bound is proved when
\(\alpha^2q^2\le\frac12\) and below the capacity of
Corollary~\ref{mru:cor:N1}. Open are the one-insider case at large
capacity with frequent batches, which is reduced to the persistence
property of Proposition~\ref{mru:prop:red}, uniqueness of the solution
(reduced to (U1) and (U2) of Section~\ref{mru:sec:planar}), and a club
optimum and free entry along the transition. For independent private signals
Section~\ref{ji:sec} gives a closed-form three-state equilibrium on a
one-parameter family of costs and Section~\ref{igr:sec} constructs the
exact best-response hierarchy (which adds one private state per step and
converges geometrically to machine precision in all 34 tested economies);
analytical convergence of the hierarchy, whether the generic equilibrium
statistic is infinite-dimensional, global optimality of precision beyond
a finite grid, and uniqueness are open (Remark~\ref{igr:rem:scope}).
\item \emph{The value hypothesis of Law~I.}
Sections~\ref{lp:sec} and~\ref{ld:sec} settle the one-period hypothesis
in the quadratic and Gaussian-exponential classes and to first order for
smooth utilities, solve the continuous-time Kim--Omberg power-utility
access problem for terminal wealth (determining the exact datewise
excess and where Law~I holds or fails), and establish the
public-covariance normalisation for discrete reports with prior-dependent
sharp constant \(K(q)=L(q_{\min})\) for logarithmic utility.
Section~\ref{lv:sec} proves the verification theorem on access
schedules, the identity \(K(q)=L(q_{\min})\) for every finite state
space, and the symmetric binary inequality of
Example~\ref{lp:ex:binary}. Open: horizons at or beyond the explosion
time \(\theta^*\) for \(\gamma<1\);
intermediate consumption and vector Ornstein--Uhlenbeck forecasts; an aggregate
form of Theorem~M for discrete reports when buyers mix exponential and
logarithmic classes (where no single normalisation admits a finite
constant in both); and exposure news under exponential utility outside the
Gaussian case.
\end{enumerate}

\paragraph{Invisibility and verification timing.}
\begin{enumerate}[resume]
\item \emph{The single-bond value.}
The value of \(\mathfrak D_\infty(v,C)\) for \(C>0\) and whether it is
the value of a stationary variational problem; an explicit optimal
bond, and whether the least favourable deviation of
Theorem~\ref{sa:thm:saddle} is generated by an admissible strategy; the
break-even bond size, known only within an interval; the reverse rate of
convergence in the horizon (the forward rate has a constant of order
one, Theorem~\ref{tk:thm:main}); a certified lower bound for the
finite-horizon deterrence gain \(\mathfrak D_h\) against all
admissible strategies at a horizon of a few hundred, or for the block
functional of Theorem~\ref{tk:thm:storage}, to which the transfer
could be applied; an interval certificate of the transfer constant; a
finite-horizon version of
Theorem~\ref{ob:thm:main}, and a comparison step for adapted
deviations, which would raise that bound
(Remarks~\ref{sa:rem:open}, \ref{ml:rem:read}, \ref{tk:rem:scope}
and~\ref{ob:rem:status}). Minimax equality
under random pricing rules and simultaneous moves is not addressed.
\item \emph{Adapted gains and the secret date.}
Theorem~5.14 for gain schedules adapted to order flow that are not
piecewise constant in time (Remark~\ref{sa:rem:obstruction}); the
first-order law of Theorem~\ref{ha:thm:unif} for such schedules, and
the value of \(G(v)-R_H(v,z)\) at a fixed positive \(z\)
(Remark~\ref{ha:rem:unifscope}); the order of the small-signal and
long-horizon limits.
\item \emph{Nonlinear deviations.}
A finite-amplitude deterrence threshold for nonlinear deviations beyond
the margin of Certificate~\ref{ha:cert:nonlin}, and a finite-horizon
version from a non-stationary start; the first-order value of
Remark~\ref{ha:rem:tangent} is not a threshold, and neither is the
first-order ceiling of Theorem~\ref{cb:thm:ceil}. A proof or refutation
of the tail-decay hypothesis of Remark~5.26(2), and an analytic argument
that replaces the finite-horizon test of Certificate~5.24 and decides
horizons below \(160\) (Remark~5.27).
\item \emph{Invisible strategies and marks.}
Global optimality of time-varying gains in the invisible family
(Chapter~\ref{sec:timing}); a sufficient funded mark sanction; repeated
deviations under two delayed marks (Chapter~\ref{ch:jumps-marks}).
\end{enumerate}

\paragraph{Several assets.}
\begin{enumerate}[resume]
\item \emph{Discontinuous equilibria.}
Whether the criterion for continuous cuts of
Proposition~\ref{ha:prop:contcut} is an equivalence outside the
quasi-convex case of Proposition~\ref{cb:prop:qc}; the boundary case;
discontinuous cut functions, cuts that depend on the signal beyond the
statistic used here, countably many cells and incomplete markets
(Section~\ref{ha:app:ree}).
\item \emph{Observed capacities and contagion.}
Asymmetric equilibria of the capacity stage with observed capacities for
$N\ge3$ and the global best response for $a>0$
(Section~\ref{ca:sec:obs}); equilibrium with reoptimised intensities
under correlated fundamentals, and strategies that trade one asset on
information about another (Section~\ref{ca:sec:multi}).
\end{enumerate}

\paragraph{Supplementary results of Appendix~\ref{app:complements}.}
\begin{enumerate}[resume]
\item \emph{Policy iteration in the Kyle model.}
The number of unstable directions at a fixed point whose word of signs
has a run of positive signs longer than $25$, where only the parity is
proved (Proposition~\ref{cb:prop:parity}); a proof of
Theorem~\ref{cb:thm:count} without ball arithmetic; the fixed points
that attract the iteration (Section~\ref{cb:sec:kyle}).
\item \emph{Variance deflation.}
Theorem~\ref{cb:thm:causal} for strategies whose conditional variance
has a martingale part; a characterisation of the filters that earn more
than the recommended rate while lowering the smoothing variance
(Section~\ref{cb:sec:mark}).
\item \emph{Learning capital and error time.}
A derivation of the sandwich of Assumption~\ref{cb:ass:sw} and of the
feedback term of Section~\ref{cb:sec:errtime} from an equilibrium
model; a dynamic version of the fixed-fee hurdle of
Theorem~\ref{cb:thm:ff}; an upper bound $2L/k+o(L)$ on the expected
error time for symmetric windows with decoys on both sides; any bound on
a finite horizon when $(2\gamma-1)t>1$, and whether the expected error
time is infinite under the prior of Theorem~\ref{cb:thm:pre}.
\item \emph{The first-order sanction ceiling.}
A derivation of the two-coordinate score of Section~\ref{cb:sec:ceil}
from the model of Chapter~\ref{sec:timing}; an interval enclosure of
$Z^\ast$; the corresponding statement for deviations of positive
amplitude.
\end{enumerate}

\paragraph{Identification, the companion part and formalization.}
\begin{enumerate}[resume]
\item \emph{Identification.}
A finite-sample version of the margin filter:
Theorems~\ref{cs:thm:ident} and~\ref{cs:thm:filter} identify from
population moments, and confidence-adjusted cost bounds and a
classification rule for the insider count with controlled error are
open. Under hidden entry the appendix gives inequalities and no
inversion for the number of insiders
(Chapter~\ref{ch:identification}).
\item \emph{The pre-registered test.}
Four items stand before the plan of Chapter~\ref{ch:prereg} can be
locked: the open slots of the tick-size arm (size control under a
proportional tick effect, the refutation rule as registered, the count
of stocks with a binding spread; Section~\ref{pr:sec:open-v12}), the
choice of the shock design of the disclosure arm, the decision on the
equivalence margin, and a re-run with parameters from the pre-period
(Section~\ref{pr:sec:power}).
\item \emph{Tests out of sample.}
Use permanent price innovations and samples with independent events
across multiple dates. In fund data, match holdings and costs to
benchmark returns over several quarters, recompute the style-index
means of Table~\ref{tab:emp-active} on the uniquely linked rows
(Section~\ref{ha:app:ncsr}), and reserve a held-out sample for the unit
fee pass-through restriction (\(\beta=-1\) in
Chapter~\ref{ch:empirical}). Report power against economically
specified alternatives alongside any rejection.
\item \emph{Formalization and certificates.}
Connect the observation filtration to the innovation representation,
prove the martingale conditions for likelihood changes, and verify
the ergodic HJB inequality over the stated adapted class. Derive
formally the interval enclosures supplied to the rational partition
theorem, and regenerate independently the tiles of Certificate~5.25 and
the recorded items of Certificate~5.24
(Section~\ref{lean:sec:intervals}). The results listed at the end of
Section~\ref{lean:sec:scope} have no formal counterpart.
\item \emph{Priority.}
Targeted literature searches have been made for the sections and
appendices listed in the introduction; none is exhaustive. What
remains: a systematic search for the results added without a separate
search (the binary duopoly conditional exponent and constant-signal
expansion, the exact discrete one- and two-auction binary results, the
sharpened transfer constant, and the complements other than the
multi-asset equilibria and the count law for policy iteration), and
a search of the literature on Hermite expansions and on tests of
normality for the inequalities of Section~\ref{mod:md} in their purely
analytic form.
\end{enumerate}

\section{Closing synthesis}
\label{sec:synthesis}

The results of this monograph bound one object, the squared price
error and its three legs, from below over every equilibrium of a
stated class. Read together they say that accuracy is supplied by
agents who must be paid out of the error they remove, through a
record that limits what payment can condition on. Law~I prices the
information, Law~III the entry of those who hold it, and Law~IV the
capacity through which it reaches the price. Chapter~\ref{ch:joint}
puts information cost, capacity and entry into one economy and shows
that there the costs compound, by a factor that for a Brownian
fundamental is at most \(y_\star=1.9051661\ldots\).
Chapters~\ref{ch:beyond-linear} and~\ref{ch:nongaussian} show how far
the strategic floor survives imperfectly correlated signals, nonlinear
perturbations and non-Gaussian fundamentals (where \(\tfrac13\) is the
unique Gaussian minimum of \(\phi^*\)), while
Chapter~\ref{ch:dynamic-capacity} shows that committed time-varying
capacity preserves the fold \(F_c\) and breaks the static floor \(2k\).
Law~II, its jump extensions and multi-mark decay law
(Chapter~\ref{ch:jumps-marks}), the exact equality of informed order
flow with noise, and the observational equivalence of public price and
order flow across cost structures (Chapter~\ref{ch:identification})
bound what the public record can carry or identify at any price. The
disclosure theorems are the comparative statics of the entry law in
public precision.

The appendices move four boundaries of these statements. With
dispersed signals rent descent is a theorem in continuous time. Under
hidden entry the informed rent and the price error are tied by a
frontier that every equilibrium respects, with a positive error floor,
while existence is known only in a capped strategy class and, without
a cap, for one potential insider and a single auction. The Law~IV
profile is an equilibrium against all adapted order rates when capacity
is committed, and it admits a profitable deviation when capacity can
react to the state. For the secret audit date
the single-bond problem has a minimax value at each horizon and a
long-horizon limit whose value is not known.

The comparison with \citet{grossmanstiglitz1980}, \citet{kyle1985},
\citet{back1992}, \citet{holdensubrahmanyam1992},
\citet{caldenteystacchetti2010} and \citet{cetin2025} is given result by
result in Section~\ref{front:overview}.

The laws are conditional inequalities and do not measure the efficiency
of any actual market. Uniqueness in the strategic law is within the
affine Markov class with identically informed insiders, with local
uniqueness beyond it only in the one-shot game; under hidden entry only
bounds, existence in a capped strategy class and existence without a
cap for one potential insider and a single auction are proved; and the
continuous-time stochastic steps are proved in prose and not in the
kernel. No result has been examined by an independent human referee.

\section*{Acknowledgements}
The author thanks Pasi Matilainen, Juho Kanniainen, Pekka Abrahamsson
and Heikki Hämäläinen.

\section*{AI disclosure}
The author directed the research and takes responsibility for the
results. AI agents assisted with literature searches, derivations,
computation, Lean formalization, checking and drafting. Reported parallel agent-hours total 19,049 h 34 min across 14,602 runs
and 3,528 swarm agents, with up to approximately 300 agents running
concurrently. No independent human peer review of the headline claims
has taken place.

\appendix
\part*{Appendices: complements and proofs}\addcontentsline{toc}{part}{Appendices: complements and proofs}
\chapter{Hidden entry}\label{app:hidden_entry}

Chapter~\ref{sec:strategic} solves the one-lot auction when the number of
insiders is public before trading. Section~\ref{sec:law3-boundary} records
three facts about the case in which entry is hidden: the one-insider
window collapses in fast trading, a pool of two obeys two elementary
bounds, and a continuous-time Poisson pool obeys outer bounds. It lists
as open the existence of a hidden-entry equilibrium, the limit of its
price error as the trading interval vanishes, and the comparison with
observable mixed entry.

This appendix proves the general statements behind those facts and
adds two existence theorems. Section~\ref{mod:he} treats a pool of any
size, including the Poisson pool, with unrestricted trading strategies.
Its results are necessary conditions: a sharp inequality between the
informed rent and the price error (Theorem~\ref{he:thm:frontier}), the
exclusion of no-entry and, in the linear class and for small trading
intervals, of every deterministic number of entrants
(Theorem~\ref{he:thm:nopure}), bounds on the expected number of entrants
that are uniform in the trading interval (Theorem~\ref{he:thm:entry}), and
a positive lower bound on the price error that depends only on the
normalized cost (Theorem~\ref{he:thm:floor}). Section~\ref{mod:dh2} treats
two potential insiders. It writes the exact belief recursion and proves
that an equilibrium exists, entry probability included, when orders and
deviations are confined to a compact class of capped Lipschitz
strategies (Theorem~\ref{dh2:thm:exist}). Section~\ref{hu:sec:one}
removes the cap in one case: for one potential insider and a single
auction a trading equilibrium in unrestricted order functions exists
for every entry probability (Theorem~\ref{hu:thm:one}).
Section~\ref{hu:sec:band} sharpens the frontier under hidden entry and
with it the floor for symmetric pools: for two potential insiders the
error is at least $\bigl((4z^2-1)/(4z^2+1)\bigr)^2$ at the normalized
cost $z>\tfrac12$, and the full bound, evaluated numerically, exceeds
$\tfrac13$ for $z\ge0.743$ (Corollary~\ref{hu:cor:floor},
Theorem~\ref{hu:thm:band}). Existence in unrestricted strategies for
two or more potential insiders or for more than one auction, the limit
of the price error and the comparison with observable mixed entry
remain open; Section~\ref{he:sec:status} states exactly which parts are
closed. Section~\ref{hf:sec} removes the symmetry assumption from the
floor: in every equilibrium in which the market maker does not observe
entry, with any pool and any strategies, the error is at least a
closed-form function $L_*(z)$ that exceeds the universal floor
$V_{\min}(z)$ at every cost and exceeds $\tfrac13$ for $z\ge1.0449$
(Theorem~\ref{hf:thm:floor}).

Uncertainty about whether a trader is informed is studied by
\citet{chakrabortyyilmaz2004jet}, \citet{backcrottyli2018} and
\citet{rossitinn2021}, and unobservable information acquisition by
\citet{banerjeebreondrish2020}; the Poisson pool is the device of
\citet{myerson1998}. \citet{cetinlin2026} study a one-period limit
order market in which the number of informed traders is random and its
realization is not seen by the liquidity suppliers. We know of no earlier rent-error frontier or error
floor for a random number of insiders, and a targeted literature search
found no earlier statement of the single-auction uncapped optimality
characterization of Section~\ref{hu:sec:one} or of the sharpened
symmetric-pool floor and band of Section~\ref{hu:sec:band}.

% ===== module he =====
\begingroup
\providecommand{\E}{}\renewcommand{\E}{\mathbb E}
\providecommand{\Prob}{}\renewcommand{\Prob}{\mathbb P}
\providecommand{\Gmax}{}\renewcommand{\Gmax}{G_{\max}}
\providecommand{\Vbar}{}\renewcommand{\Vbar}{\bar V}
\section{Hidden costly entry in the random-deadline auction}\label{mod:he}

Under observable entry and a cost inside the monopoly window, the
fast-trading limit has exactly one insider and a lifetime-weighted
price error of $\tfrac13$ of the prior variance (Theorem~E of
Section~\ref{sec:law3-entry}). This section asks what becomes of that
constant when entry is hidden. The answer has four parts. The value
$\tfrac13$ is not an equilibrium constant: for every fixed cost below
the profit ceiling and all small trading intervals the one-insider
profile is not an equilibrium. The error does not vanish at a fixed
cost. It can exceed $\tfrac13$. The value $\tfrac13$ remains the only
error at which the informed can collect the whole profit ceiling, and
the distance of the hidden-entry error from $\tfrac13$ is controlled by
the share of the ceiling that entrants do not collect. The limit of the
error itself is not determined.

\subsection{Model and equilibrium}\label{he:sec:model}

\paragraph{Primitives.}
The model is that of Section~\ref{sec:law3-model}. A value
$v\sim\mathcal N(0,\Sigma_0)$ is announced at a time
$L\sim\mathrm{Exp}(\nu)$ independent of everything else. Batch auctions
take place at $\Delta,2\Delta,\dots$; auction $t$ is reached with
probability $q^t$, where
\[
 q=e^{-D},\qquad D:=\nu\Delta .
\]
Noise traders submit independent orders $u_t\sim\mathcal N(0,s^2)$,
$s=\sigma\sqrt\Delta$. A pool of $N\ge1$ identical potential insiders
decide simultaneously, at the birth of the lot, whether to pay $k>0$
and learn $v$ exactly. The entry decisions are independent of $v$ and
of the noise. The realized number of entrants is $n$. An entrant $i$
submits a market order $x_{i,t}$ at every auction that is reached;
$x_{i,t}$ is measurable with respect to $v$, the public history of
aggregate order flows $y_j=\sum_i x_{i,j}+u_j$, $j<t$, the entrant's own
past orders, and private randomization, and it is chosen before $u_t$
is drawn. A competitive market maker observes the flows only and sets
\[
 p_t=\E[v\mid y_1,\dots,y_t],\qquad p_0=0 .
\]
All quantities indexed by $t$ are defined on the path on which the lot
is still alive; the deadline is independent, so that the expected
trading gain of entrant $i$ is $\sum_{t\ge1}q^t\,\E[x_{i,t}(v-p_t)]$.
A profile is \emph{admissible} if orders are square integrable at each
date and the survival-weighted expected absolute gains are summable.
The letter $p$ without a time index is an entry probability; $p_t$ is a
price.

Entry is \emph{observable} if $n$ is public before the first auction
and \emph{hidden} if the market maker and the other entrants never
observe it. Under hidden entry the market maker knows the equilibrium
entry probabilities and the equilibrium trading strategies and updates
a joint posterior on $(v,n)$ by Bayes' rule.

\paragraph{Scales.}
With $\Gmax$ and $z$ as in Section~\ref{sec:law3-model} and $G_\Delta$
as in Lemma~M there,
\[
 \Gmax:=\sigma\sqrt{\frac{\Sigma_0}{2\nu}},\qquad z:=\frac k{\Gmax},\qquad
 s\sqrt{\Sigma_0}=\Gmax\sqrt{2D},\qquad
 G_\Delta:=\Gmax\sqrt{\frac{2D}{e^{2D}-1}}<\Gmax .
\]
Write $\Sigma_t:=\E[(v-p_t)^2]$, $h_t:=\E[(p_t-p_{t-1})^2]$,
$a_t:=h_t/\Sigma_0$, and define the \emph{lifetime-weighted price
error} and its complement
\[
 \Vbar:=(1-q)\sum_{t\ge0}q^t\,\frac{\Sigma_t}{\Sigma_0},\qquad U:=1-\Vbar .
\]
Chapter~\ref{sec:strategic} writes $\bar V$ for the error before division
by $\Sigma_0$; here $\Vbar$ is the normalized quantity throughout. $\Pi$
denotes the total expected trading gain of all entrants and $W$ the
expected trading gain of one entrant in a symmetric profile
(Section~\ref{sec:law3-boundary} uses $W_{\mathrm{hid}}$ for a set of
costs; that set is written out below).

\paragraph{Known count.}
For an integer $m\ge1$ let $r_m=r_m^*(q)\in(\tfrac1{m+1},1)$ be the root
of \eqref{eq:law3-root}, that is of
$(m+1)r-1=q\,r^{3/2}(1+(m-1)r)$. By Theorem~U of
Section~\ref{sec:law3-model}, when the count $m$ is common knowledge
the symmetric linear Markov equilibrium $x_{i,t}=\beta_t(v-p_{t-1})$ is
unique in its class and has
\begin{equation}\label{he:eq:known}
 \frac{\Sigma_t}{\Sigma_0}=r_m^t,\qquad
 \pi_m=\frac{s\sqrt{\Sigma_0}}{m}\,\frac{q\sqrt{r_m(1-r_m)}}{1-q\sqrt{r_m}},\qquad
 \Vbar=f_m(q):=\frac{1-q}{1-q\,r_m},
\end{equation}
with $\lambda_t\beta_t=(1-r_m)/m$ and, for $m=1$, price impact
$\lambda_t=s^{-1}\sqrt{(1-r_1)\Sigma_0}\;r_1^{t/2}$. The following facts
are proved in Chapter~\ref{sec:strategic}
(Sections~\ref{sec:law3-descent} to~\ref{sec:law3-boundary}):
$\pi_1>\pi_2>\cdots>0$; as $D\downarrow0$,
$r_1=1-2D+10D^2+O(D^3)$, $\pi_1=\Gmax(1-\tfrac32D+O(D^2))$ and
$f_1=\tfrac13+\tfrac{11}9D+O(D^2)$, while for $m\ge2$,
$r_m\to\bar r_m<1$, $\pi_m=O(\sqrt\Delta)$ and $f_m=O(\Delta)$; in
particular $\pi_2/\Gmax=\tfrac{C_2}{2}\sqrt{2D}\,(1+O(D))$ with
$C_2=1.8366090637847936\ldots$. Under observable entry and
$\pi_2<k<\pi_1$, every pure and every sequential equilibrium has
exactly one insider, and $\Vbar=f_1(q)\to\tfrac13$ as
$\Delta\downarrow0$ for every fixed $z\in(0,1)$ (Theorem~E). A
statement \emph{in the linear class} is a statement about profiles in
which, whenever the number of entrants is commonly known to equal $m$,
the entrants and the market maker play \eqref{he:eq:known}.

\begin{definition}[hidden-entry equilibrium]\label{he:def:eq}
A \emph{hidden-entry equilibrium} consists of entry probabilities
$(p_i)_{i\le N}$, an admissible profile of trading strategies for
entrants, and the price process above, such that no potential insider
gains by changing the entry decision or the trading strategy, the
rivals' strategies and the pricing rule being held fixed. It is
\emph{symmetric} if $p_i\equiv p$ and all entrants use the same
strategy. A profile of entry probabilities and admissible strategies
with Bayesian prices is \emph{entry-rational} if every player who
enters with positive probability has an expected trading gain of at
least $k$; every hidden-entry equilibrium is entry-rational.

In the \emph{Poisson pool} the number of entrants is Poisson with mean
$\mu\ge0$, all entrants use the same strategy, and an entrant faces a
number of rivals that is again Poisson with mean $\mu$. A
\emph{Poisson-pool equilibrium} is such a profile in which the trading
strategy is a best response and, when $\mu>0$, an entrant's value $W$
equals $k$, while for $\mu=0$ no single entrant can gain more than
$k$. It is the formal limit $N\to\infty$, $Np\to\mu$ of the symmetric
finite pool; no convergence of finite-pool equilibria is asserted.
\end{definition}

Every flow history has positive density under every strategy profile,
because the noise is Gaussian. Prices are therefore determined by
Bayes' rule after every history, and no off-path beliefs need to be
specified.

\subsection{Three identities}

The first lemma repeats Lemma~M of Section~\ref{sec:law3-model} in the
form needed below, with the intermediate inequality that Lemma~M
integrates out.

\begin{lemma}[flow identity and ceiling]\label{he:lem:M}
For any number of entrants, any admissible strategies and any
observability of entry, with $X_t$ the total informed order,
\[
 \E[X_t(v-p_t)]=\E[u_t(p_t-p_{t-1})]\le s\sqrt{h_t},\qquad
 \sum_{t\ge1}h_t\le\Sigma_0,\qquad
 \Pi\le s\sum_{t\ge1}q^t\sqrt{h_t}\le G_\Delta .
\]
\end{lemma}
\begin{proof}
The flow $y_t=X_t+u_t$ is measurable with respect to the market maker's
information at $t$, so $\E[(v-p_t)y_t]=0$ and
$\E[X_t(v-p_t)]=-\E[u_t(v-p_t)]=\E[u_tp_t]=\E[u_t(p_t-p_{t-1})]$,
because $u_t$ is centered and independent of $v$ and of the history
before $t$. The Cauchy--Schwarz inequality gives the first bound. The
prices form a square-integrable martingale with $p_0=0$ and
$\E[p_t^2]\le\Sigma_0$, which gives the second. A second application
of the Cauchy--Schwarz inequality gives
$\sum q^t\sqrt{h_t}\le\sqrt{\Sigma_0}\,q/\sqrt{1-q^2}$, and
$s\sqrt{\Sigma_0}\,q/\sqrt{1-q^2}=G_\Delta$.
\end{proof}

\begin{lemma}[error identity]\label{he:lem:U}
$U=\sum_{t\ge1}q^t a_t$.
\end{lemma}
\begin{proof}
$\Sigma_t=\Sigma_0-\sum_{j\le t}h_j$ and
$(1-q)\sum_{t\ge j}q^t=q^j$.
\end{proof}

\begin{lemma}[absence floor]\label{he:lem:abs}
If the entry decisions are independent of $(v,u)$ and entry is hidden,
then $\Sigma_t\ge\Sigma_0\,\Prob(n=0)$ for every $t$, hence
$U\le\Prob(n\ge1)\le\min\{1,\E[n]\}$ and $\Vbar\ge\Prob(n=0)$. In a
symmetric profile $\Prob(n=0)=(1-p)^N$; in the Poisson pool
$\Prob(n=0)=e^{-\mu}$.
\end{lemma}
\begin{proof}
On $\{n=0\}$ the flows are noise, and $v$ is independent of the noise
and of the entry decisions; therefore
$\E[v\,p_t\mathbf 1_{n=0}]=0$ and
$\E[p_t^2]=\E[v\,p_t]=\E[v\,p_t\mathbf 1_{n\ge1}]\le\sqrt{\Sigma_0\Prob(n\ge1)}\sqrt{\E[p_t^2]}$.
Thus $\E[p_t^2]\le\Sigma_0\Prob(n\ge1)$, and
$\Sigma_t=\Sigma_0-\E[p_t^2]$.
\end{proof}

For $N=2$ this is the proposition on uniform bounds of
Section~\ref{sec:law3-boundary}.

\paragraph{A finite number of auctions.}
Lemmas~\ref{he:lem:M} to~\ref{he:lem:abs} use no property of the
strategies beyond admissibility. They therefore hold when trading
stops after $T$ auctions: such a profile is a profile of the present
model in which all orders vanish after date $T$, so that $p_t=p_T$,
$a_t=0$ for $t>T$ and
$\Vbar=(1-q)\sum_{t<T}q^t\Sigma_t/\Sigma_0+q^T\Sigma_T/\Sigma_0$. The
same remark applies to Theorem~\ref{he:thm:frontier} and to
Theorem~\ref{he:thm:floor}(1), which are statements about admissible
profiles and about entry-rational profiles.

\subsection{The rent--error frontier}

For $c>-1$ put
\begin{align*}
 I_0(c)&:=\int_0^1\frac{x\,dx}{1+cx}=\frac{c-\ln(1+c)}{c^2},\qquad
 I_1(c):=\int_0^1\frac{x\,dx}{(1+cx)^2}=\frac{\ln(1+c)-\frac{c}{1+c}}{c^2},\\
 I_2(c)&:=\int_0^1\frac{x^2\,dx}{(1+cx)^2}=\frac{c-2\ln(1+c)+\frac{c}{1+c}}{c^3},
\end{align*}
with $I_0(0)=I_1(0)=\tfrac12$, $I_2(0)=\tfrac13$, and define for
$U\in[0,1]$
\begin{equation}\label{he:eq:Phi}
 \Phi(U):=\inf_{c>-1}\sqrt{2\,I_0(c)\,(1+cU)} .
\end{equation}
In this appendix $\Phi$ always denotes this function, not the normal
distribution function.

\begin{theorem}[rent--error frontier]\label{he:thm:frontier}
For every $\Delta>0$, every number of informed traders, every
admissible profile of strategies and every observability of entry,
Bayesian prices imply
\begin{equation}\label{he:eq:frontier}
 \frac{\Pi}{\Gmax}\ \le\ \Phi(U)=\Phi(1-\Vbar).
\end{equation}
The function $\Phi$ has the following properties.
\begin{enumerate}
\item $\Phi^2$ is concave and continuous on $[0,1]$,
 $\Phi(0)=\Phi(1)=0$, and $\Phi(U)\le\min\{1,\sqrt{2U}\}$.
\item For $U\in(0,1)$ the infimum in \eqref{he:eq:Phi} is attained at the
 unique $c$ with $U=I_2(c)/I_1(c)$, and
 $\Phi(U)=\sqrt2\,I_0(c)/\sqrt{I_1(c)}$. The map $c\mapsto I_2/I_1$
 decreases from $1$ to $0$ on $(-1,\infty)$.
\item $\Phi(U)=1$ if and only if $U=\tfrac23$, that is
 $\Vbar=\tfrac13$, and
 $\Phi(U)=1-\tfrac94\bigl(U-\tfrac23\bigr)^2+O\bigl(|U-\tfrac23|^3\bigr)$.
\item $U\mapsto\Phi(U)/U$ is nonincreasing on $(0,1]$, tends to
 $\infty$ as $U\downarrow0$ and to $0$ as $U\uparrow1$.
\item The bound is sharp in the fast-trading limit: for every
 $U\in(0,1)$ there are admissible profiles with one informed trader
 and Bayesian prices whose pairs $(U,\Pi/\Gmax)$ converge to
 $(U,\Phi(U))$ as $\Delta\downarrow0$; at $U=\tfrac23$ the known-count
 monopoly equilibrium \eqref{he:eq:known} is such a profile.
\end{enumerate}
\end{theorem}
The peak $\Phi(2/3)=1$, the positivity $V_{\min}(z)>0$ and the
threshold $1/\ln3$ of Corollary~\ref{he:cor:third} are formalized in the
Lean module \texttt{HiddenEntryFrontierCore}, with the frontier
inequality as a hypothesis (Section~\ref{lean:sec:standalone}).

\begin{proof}
By Lemmas \ref{he:lem:M} and \ref{he:lem:U},
$\Pi/(s\sqrt{\Sigma_0})\le\sum_{j\ge1}q^j\sqrt{a_j}$ with $a_j\ge0$,
$\sum a_j\le1$ and $\sum q^ja_j=U$. Let $\kappa_0\ge0$ and
$\kappa_1>-\kappa_0$, and put $\kappa(x):=\kappa_0+\kappa_1x$, which is
positive on $(0,1)$. From
$x\sqrt a\le x^2/(4\kappa)+\kappa a$ with $x=q^j$, $\kappa=\kappa(q^j)$,
\[
 \sum_{j\ge1}q^j\sqrt{a_j}\le\sum_{j\ge1}\psi(q^j)+\kappa_0\sum_ja_j+\kappa_1\sum_jq^ja_j
 \le\sum_{j\ge1}\psi(e^{-jD})+\kappa_0+\kappa_1U,\qquad
 \psi(x):=\frac{x^2}{4\kappa(x)} .
\]
Since $\psi'(x)=x(2\kappa_0+\kappa_1x)/(4\kappa(x)^2)>0$ on $(0,1)$,
the terms $\psi(e^{-jD})$ decrease in $j$ and
\[
 \sum_{j\ge1}\psi(e^{-jD})\le\int_0^\infty\psi(e^{-D\tau})\,d\tau
 =\frac1D\int_0^1\frac{x\,dx}{4(\kappa_0+\kappa_1x)} .
\]
Substitute $(\kappa_0,\kappa_1)=(\kappa,c\kappa)/\sqrt D$ with
$\kappa>0$, $c>-1$, and use
$s\sqrt{\Sigma_0}/\sqrt D=\sqrt2\,\Gmax$:
\[
 \frac{\Pi}{\Gmax}\le\sqrt2\Bigl[\frac{I_0(c)}{4\kappa}+\kappa\,(1+cU)\Bigr].
\]
Minimizing over $\kappa$ gives $\sqrt{2I_0(c)(1+cU)}$, and the
infimum over $c$ gives \eqref{he:eq:frontier}.

(1) $\Phi^2$ is an infimum of affine functions of $U$, hence concave
and upper semicontinuous; a concave function on $[0,1]$ is lower
semicontinuous at the endpoints and continuous inside, so $\Phi^2$ is
continuous. The choice $c=0$ gives $\Phi\le1$. Since
$cI_0(c)=1-\ln(1+c)/c<1$ for $c>0$,
$2I_0(c)(1+cU)<2U+2/c$, and $c\to\infty$ gives $\Phi^2\le2U$; in
particular $\Phi(0)=0$. As $c\downarrow-1$,
$I_0(c)(1+c)\to0$, so $\Phi(1)=0$.

(2) Differentiation under the integral gives $I_0'=-I_2$ and the
identities $I_0+cI_0'=I_1$, $I_1+cI_2=I_0$. The stationarity condition
of $c\mapsto I_0(c)(1+cU)$ is $-I_2(1+cU)+I_0U=0$, that is
$U=I_2/I_1$, and then $2I_0(1+cU)=2I_0(I_1+cI_2)/I_1=2I_0^2/I_1$. The
ratio $I_2/I_1$ is the mean of $x$ under the probability density
proportional to $x(1+cx)^{-2}$ on $[0,1]$; this family is decreasing
in $c$ in the likelihood-ratio order, so the mean is strictly
decreasing, with limits $1$ at $c\downarrow-1$ and $0$ at
$c\to\infty$. Since $\ln[I_0(c)(1+cU)]$ has derivative
$(I_0U-I_2(1+cU))/(I_0(1+cU))=I_1(U-I_2/I_1)/(I_0(1+cU))$, negative
before the stationary point and positive after it, the stationary
point is the global minimizer.

(3) At $c=0$, $U=\tfrac23$ and $\Phi=1$; for $c\ne0$ the
Cauchy--Schwarz inequality
$I_0^2=(\int x(1+cx)^{-1}dx)^2<\int x\,dx\int x(1+cx)^{-2}dx=I_1/2$ is
strict, so $\Phi<1$. The series
$2I_0=1-\tfrac23c+\tfrac12c^2+O(c^3)$,
$2I_1=1-\tfrac43c+\tfrac32c^2+O(c^3)$,
$I_2=\tfrac13-\tfrac12c+O(c^2)$ give $U-\tfrac23=-\tfrac19c+O(c^2)$ and
$\Phi=1-\tfrac1{36}c^2+O(c^3)$.

(4) $\Phi=\sqrt{\Phi^2}$ is concave with $\Phi(0)=0$, so $\Phi(U)/U$ is
nonincreasing. As $U\downarrow0$ the minimizing $c$ tends to infinity
and $\Phi(U)^2/U=2I_0^2/(I_1U)=2I_0^2/I_2\to2$, so
$\Phi(U)/U\sim\sqrt{2/U}\to\infty$; $\Phi(1)=0$ and continuity give the
other limit.

(5) Let a single informed trader commit to
$x_t=\beta_t(v-p_{t-1})$ with deterministic $\beta_t\ge0$. Then all
variables are jointly Gaussian, $p_t-p_{t-1}=\lambda_ty_t$, and
$\E[x_t(v-p_t)]=\E[u_t(p_t-p_{t-1})]=\lambda_ts^2=s\sqrt{h_t}\,
\sqrt{s^2/(\beta_t^2\Sigma_{t-1}+s^2)}$. Any sequence $a_j\ge0$ with
$\sum_ja_j<1$ is generated by a suitable $(\beta_t)$, and
$\beta_t^2\Sigma_{t-1}/s^2=h_t/\Sigma_t$. Fix $c>-1$ and take $a_j$
proportional to the Riemann discretization
$D\,x_j^2(1+cx_j)^{-2}$, $x_j=q^j$, of the extremal
density, with total mass $1-\varepsilon$; then $a_j=O(D)$ uniformly
and $\Sigma_t\ge\varepsilon\Sigma_0$, the last square root tends to one
uniformly in $j$, and, letting $D\downarrow0$ and then
$\varepsilon\downarrow0$, the Riemann sums of $U$ and of $\Pi/\Gmax$
converge to $I_2/I_1$ and $\sqrt2I_0/\sqrt{I_1}$. For $c=0$ the
extremal sequence is $a_j\propto q^{2j}$, which is the path of
\eqref{he:eq:known} with $m=1$ to leading order, and
$\pi_1/\Gmax\to1$, $f_1\to\tfrac13$.
\end{proof}

\begin{remark}\label{he:rem:band}
Theorem \ref{he:thm:frontier} refines the ceiling $\Pi\le G_\Delta<\Gmax$
of Lemma~M: the ceiling is approached only if the lifetime-weighted
error is close to $\tfrac13$. For $e\in(0,1]$ the set
$\{V\in[0,1]:\Phi(1-V)\ge e\}$ is a closed interval
$[V_-(e),V_+(e)]\subset(0,1)$ containing $\tfrac13$, by the concavity of
$\Phi^2$. If $\Pi/\Gmax\ge1-\delta$ then
$\Vbar\in[V_-(1-\delta),V_+(1-\delta)]$, and
$|V_\pm(1-\delta)-\tfrac13|=\tfrac23\sqrt\delta\,(1+O(\sqrt\delta))$ by
property (3).
\end{remark}

\subsection{Hidden entry: what cannot be an equilibrium}

The next proposition is the case of one incumbent of the propositions
on the unanticipated second entrant and on the deviator's Riccati
equation in Section~\ref{sec:law3-boundary}. The derivation is repeated
because the theorem that follows uses its ingredients.

\begin{proposition}[an unanticipated entrant against monopoly pricing]\label{he:prop:dev}
Let the market maker and one incumbent play the known-count
equilibrium \eqref{he:eq:known} with $m=1$, and write $r=r_1^*(q)$. The
best response of an additional, unanticipated informed trader is
linear in the gap, has scaled continuation curvature
$A_d=\tfrac12\bigl(1-\sqrt{2(1-r)}\bigr)$, and earns
\[
 \frac{\pi_{\mathrm{dev}}}{\pi_1}=\frac{r}{1+\sqrt{2(1-r)}}
 =1-2\sqrt D+2D+D^{3/2}+O(D^2)\qquad(D\downarrow0).
\]
The thresholds $\pi_{\mathrm{dev}}$ and $\pi_2$ cross exactly once, at
$D^*=0.3383704133761107\ldots$, and
$\pi_{\mathrm{dev}}>\pi_2$ for $D<D^*$.
\end{proposition}
\begin{proof}
With $w=v-p_{t-1}$ and the deviator's order $y$, the gap after the
auction is $rw-\lambda_ty-\lambda_tu_t$, because $1-\lambda_t\beta_t=r$.
For a continuation value $H_{t+1}w^2+C_{t+1}$ and
$A_t:=q\lambda_tH_{t+1}$ the deviator maximizes
$y(rw-\lambda_ty)+(A_t/\lambda_t)\bigl[(rw-\lambda_ty)^2+\lambda_t^2s^2\bigr]$,
which gives $\lambda_ty=rw(1-2A_t)/(2(1-A_t))$, a residual gap
$rw/(2(1-A_t))$ and
\[
 \lambda_tH_t=\frac{r^2}{4(1-A_t)},\qquad
 A_t=\frac{q\,r^{3/2}}{4(1-A_{t+1})},\qquad C_t=A_t\lambda_ts^2+qC_{t+1},
\]
because $\lambda_t/\lambda_{t+1}=r^{-1/2}$. The finite-horizon
iteration from zero increases to the smaller root of
$A(1-A)=q\,r^{3/2}/4$; the root equation $2r-1=q\,r^{3/2}$ gives
$1-q\,r^{3/2}=2(1-r)$ and the stated $A_d$. The squared residual
multiplier times $q/\sqrt r$ equals $A_d/(1-A_d)<1$, which gives
admissibility and a vanishing terminal value, so the verification
argument of Theorem~U applies. Summation gives
\[
 \pi_{\mathrm{dev}}=q\Bigl[\frac{r^2\Sigma_0}{4(1-A_d)\lambda_1}+\frac{A_d\lambda_1s^2}{1-q\sqrt r}\Bigr],
\]
and division by $\pi_1$ with $\lambda_1=s^{-1}\sqrt{(1-r)r\Sigma_0}$
gives the ratio. The expansion follows from $r=1-2D+10D^2+O(D^3)$. The
factor $r/(1+\sqrt{2(1-r)})$ increases with $r$, hence with $q$, and
$\pi_1/\pi_2$ increases with $q$; the latter is proved in
Section~\ref{sec:law3-boundary} by a rational interval evaluation of
the logarithmic derivative on sixteen subintervals of $[0,1]$. Thus
$\pi_{\mathrm{dev}}/\pi_2$ is strictly decreasing in $D$, from
$+\infty$ at $D\downarrow0$ to $3/(4\sqrt2)<1$ at $D\to\infty$, which
gives the unique crossing; its location is computed by bisection in
30-digit arithmetic.
\end{proof}

\begin{theorem}[no-entry and deterministic counts]\label{he:thm:nopure}
Let entry be hidden and $N\ge2$.
\begin{enumerate}
\item For every $k>0$ and every $\Delta>0$, the profile in which
 nobody enters is not a hidden-entry equilibrium. This holds for all
 continuation strategies, for $N=1$, and for the Poisson pool with
 $\mu=0$.
\item In the linear class, a profile in which a deterministic set of
 $m\ge1$ players enters is an equilibrium only if $\pi_m\ge k$, and,
 when $m=1$, if and only if $\pi_{\mathrm{dev}}\le k\le\pi_1$.
\item Consequently, if
 \begin{equation}\label{he:eq:mixregion}
  \pi_2(\Delta)<k<\pi_{\mathrm{dev}}(\Delta)\qquad\text{or}\qquad k>\pi_1(\Delta),
 \end{equation}
 then no hidden-entry equilibrium in the linear class has a
 deterministic number of entrants. For every fixed $z\in(0,1)$ the
 first condition holds for all sufficiently small $\Delta$. To leading
 order as $D\downarrow0$, its right-hand inequality reads
 $D<(1-z)^2/4$ and its left-hand inequality reads $D<2z^2/C_2^2$;
 exact values are given in Section \ref{he:sec:num}.
\item The set of normalized costs at which the one-insider profile is
 a hidden-entry equilibrium in the linear class is
 $[\pi_{\mathrm{dev}}/\Gmax,\pi_1/\Gmax]$, of length
 $2\sqrt D-2D+O(D^{3/2})$.
\end{enumerate}
\end{theorem}
\begin{proof}
(1) If nobody enters, the flows are noise and $p_t\equiv0$ after every
history. A potential insider who enters and submits
$x_1=a\,\mathrm{sign}(v)$ in the first auction only earns
$q\,a\,\E|v|-k$, which is positive for large $a$.
(2) If the count is deterministic and equal to $m$, the market maker's
posterior on $n$ is degenerate after every history and the
continuation is the known-count equilibrium, in which an entrant earns
$\pi_m$; an entrant must not prefer to stay out. For $m=1$ and $N\ge2$
a non-entrant who enters is the unanticipated trader of Proposition
\ref{he:prop:dev} and earns $\pi_{\mathrm{dev}}-k$ at most, with
equality for its best response; the incumbent's strategy is a best
response to the pricing rule by Theorem~U. This gives both directions
for $m=1$.
(3) Since $\pi_m\le\pi_2$ for $m\ge2$, the first condition excludes
all $m\ge1$, and the second condition excludes them because
$\pi_m\le\pi_1$; (1) excludes $m=0$. The leading-order form follows
from the expansions of $\pi_{\mathrm{dev}}$ and $\pi_2$. (4) is
(2) with Proposition \ref{he:prop:dev} and
$\pi_1/\Gmax=1-\tfrac32D+O(D^2)$.
\end{proof}

\begin{remark}\label{he:rem:nopure}
Parts (2) to (4) concern the linear class only. Uniqueness of the
known-count equilibrium is proved within the affine Markov class
(Theorem~\ref{thm:law3-affine}), so a deterministic count supported by
a known-count equilibrium outside that class is not excluded. Within
the linear class the outcome with exactly one insider and error
$f_1(q)\to\tfrac13$, which is the unique pure and sequential outcome
under observable entry for every $z\in(0,1)$, is a hidden-entry
equilibrium outcome only for $z\ge1-2\sqrt D+O(D)$, hence for no fixed
$z<1$ once $\Delta$ is small. When $k>\pi_1$ nobody enters under
observable entry and prices carry no information, whereas by part (1)
every hidden-entry equilibrium has entry with positive probability at
every cost. Part (1) uses unbounded orders; it fails when orders are
capped (Remark~\ref{dh2:rem:regulated}).
\end{remark}

\subsection{Entry probability and the expected number of insiders}

For a symmetric profile with entry probability $p\in(0,1)$ entry-stage
optimality is $W=k$, and $W\ge k$ if $p=1$; by Theorem
\ref{he:thm:nopure}, $p=0$ does not occur. Let
$m_a:=(\E|\zeta|^a)^{1/a}$ for $\zeta\sim\mathcal N(0,1)$, and
\[
 x_N(p):=\frac{1-(1-p)^N}{1-p}\quad(N<\infty),\qquad x_\infty(\mu):=1-e^{-\mu}\quad(\text{Poisson pool}).
\]
The function $x_N$ increases from $0$ to $\infty$ on $[0,1)$; for $N=2$
it is the quantity $p(2-p)/(1-p)$ of Section~\ref{sec:law3-boundary}.

\begin{theorem}[bounds on entry]\label{he:thm:entry}
Let entry be hidden.
\begin{enumerate}
\item \emph{Upper bound, every $\Delta$.} In every entry-rational
 profile, in particular in every hidden-entry equilibrium, symmetric
 or not, with any pool,
 \[
  \E[n]\,z\le\frac{\Pi}{\Gmax}\le\min\Bigl\{\Phi(1-\Vbar),\ \frac{G_\Delta}{\Gmax}\Bigr\}<1,\qquad
  \E[n]\le\frac2{z^2} .
 \]
 In a symmetric equilibrium with $p<1$ and in a Poisson-pool
 equilibrium the first inequality is the rent identity
 $\Pi=\E[n]\,k$; in a symmetric equilibrium $p\le G_\Delta/(N\,k)$.
\item \emph{Lower bound, every $\Delta$.} Let $(p,\cdot)$ be a symmetric
 hidden-entry equilibrium with pool size $N\ge2$, arbitrary admissible
 trading strategies, and $p<1$. For all $J\ge1$,
 $\theta_1,\dots,\theta_J\ge0$ and $\rho>1$ with $\rho(\rho-1)B_J<1$,
 where $B_j:=\sum_{i\le j}\theta_i^2$ and $\rho'=\rho/(\rho-1)$,
 \begin{equation}\label{he:eq:holder}
  z\ \ge\ \sqrt{2D}\,\sum_{j=1}^Jq^j\theta_j\Bigl[1-m_\rho m_{\rho'}\,x_N(p)^{1/\rho'}\bigl(1-\rho(\rho-1)B_j\bigr)^{-\frac{\rho+1}{2\rho}}\Bigr].
 \end{equation}
 In a Poisson-pool equilibrium the same holds with $x_\infty(\mu)$.
\item \emph{Fast-trading limit at fixed cost.} Define
 \[
  F(x):=\sup_{\substack{b,\bar\tau>0,\ \rho>1\\ \rho(\rho-1)\bar\tau b^2<1}}
  \sqrt2\,b\int_0^{\bar\tau}e^{-\tau}\Bigl[1-m_\rho m_{\rho'}\,x^{1/\rho'}\bigl(1-\rho(\rho-1)b^2\tau\bigr)^{-\frac{\rho+1}{2\rho}}\Bigr]d\tau ,
 \]
 which is nonnegative and nonincreasing with $F(0+)=\infty$, and
 $x_{\min}(z):=\inf\{x>0:F(x)\le z\}>0$. Along any sequence of
 symmetric equilibria with $p_\Delta<1$ and $\Delta\downarrow0$ at
 fixed $k=z\,\Gmax$,
 \[
  \liminf x_N(p_\Delta)\ \ge\ x_{\min}(z) .
 \]
 Hence $\liminf p_\Delta\ge p_{\min}(z;N)>0$ along any sequence of
 symmetric equilibria, where $x_N(p_{\min})=x_{\min}(z)$, and in the
 Poisson pool
 $\liminf\mu_\Delta\ge-\ln\bigl(1-x_{\min}(z)\bigr)$, while
 $\mu_\Delta<1/z$ for every $\Delta$ by (1).
\end{enumerate}
\end{theorem}

\begin{proof}
(1) Every player who enters with positive probability $p_i$ earns
$W_i\ge k$, and entry is independent of $(v,u)$, so
$\Pi=\sum_ip_iW_i\ge k\,\E[n]$, with equality if $W_i=k$ for all such
$i$. Lemma \ref{he:lem:M} and Theorem \ref{he:thm:frontier} give the
bounds on $\Pi$. By Lemma \ref{he:lem:abs}, $U\le\E[n]$, and
$\Phi(U)\le\sqrt{2U}$ gives $\E[n]z\le\sqrt{2\E[n]}$.

(2) Let $\Prob^\circ$ be the law of the value, the rivals and the flows
conditional on the absence of a fixed player; for nonnegative $f$,
$\E^\circ[f]\le\E[f]/(1-p)$, and in the Poisson pool
$\Prob^\circ=\Prob$. Write $\hat v=v/\sqrt{\Sigma_0}$,
$\hat p_j=p_j/\sqrt{\Sigma_0}$ and $\zeta_j=u_j/s$. Let that player
enter and submit $x_j=\theta_js\,\hat v$ for $j\le J$ and nothing
afterwards. The rivals' orders are functions of the value, the public
history, their own past orders and private randomization; hence the
law $\Prob^{\mathrm{dev}}$ of the value, the rivals' randomization and
the flows under the deviation is obtained from $\Prob^\circ$ by a
shift of the Gaussian noise, with density
$\mathcal L_j=\exp\bigl(\hat v\sum_{i\le j}\theta_i\zeta_i-\tfrac12\hat v^2B_j\bigr)$
on the first $j$ auctions. The deviator's gain is
\[
 \sum_{j\le J}q^j\,\E^{\mathrm{dev}}[x_j(v-p_j)]
 =s\sqrt{\Sigma_0}\sum_{j\le J}q^j\theta_j\bigl(1-\E^\circ[\hat v\mathcal L_j\hat p_j]\bigr).
\]
Conditionally on $\hat v$ and the rivals,
$\sum_{i\le j}\theta_i\zeta_i\sim\mathcal N(0,B_j)$ under
$\Prob^\circ$, so
\[
 \E^\circ\bigl[|\hat v|^\rho\mathcal L_j^\rho\bigr]=\E\bigl[|\hat v|^\rho e^{\rho(\rho-1)B_j\hat v^2/2}\bigr]
 =m_\rho^\rho\bigl(1-\rho(\rho-1)B_j\bigr)^{-(\rho+1)/2} .
\]
As in the proof of
Lemma \ref{he:lem:abs},
$\hat p_j=\E[\hat v\mathbf 1_{n\ge1}\mid y_1,\dots,y_j]$, and Jensen's
inequality gives
$\E|\hat p_j|^{\rho'}\le m_{\rho'}^{\rho'}\Prob(n\ge1)$, hence
$\E^\circ|\hat p_j|^{\rho'}\le m_{\rho'}^{\rho'}x_N(p)$. H\"older's
inequality bounds $\E^\circ[\hat v\mathcal L_j\hat p_j]$ by the product
of the two norms. The deviation cannot earn more than $k$, since the
player is willing to stay out; with $s\sqrt{\Sigma_0}=\Gmax\sqrt{2D}$
this is \eqref{he:eq:holder}.

(3) Each test integral is at most its value at $x=0$ and tends to $0$
as $\bar\tau\downarrow0$, so $F$ is nonnegative; it is nonincreasing
because each test is. Take $\theta_j=b\sqrt D$ and
$J=\lfloor\bar\tau/D\rfloor$ in \eqref{he:eq:holder}. For fixed
$(b,\bar\tau,\rho)$ the right-hand side is a Riemann sum of a
continuous function that converges, uniformly for $x$ in bounded sets,
to the integral defining $F$. Hence every finite limit point $\bar x$
of $x_N(p_\Delta)$ satisfies the limiting inequality for every test,
that is $F(\bar x)\le z$. At $x=0$ the bracket equals one and $b$ is
unrestricted as $\rho\downarrow1$, so the tests are unbounded at
$x=0$; each test is continuous in $x$, which gives $F(0+)=\infty$,
excludes the limit point $0$ and shows $x_{\min}(z)>0$. An equilibrium
with $p_\Delta=1$ satisfies $p_\Delta\ge p_{\min}$ trivially.
\end{proof}

For $N=2$, parts (2) and (3) are the proposition on the integral lower
bound on entry of Section~\ref{sec:law3-boundary}; the theorem extends
it to every pool and to the Poisson pool, and part (1) replaces the
bound $2z^2p^2\le U$ used there by the frontier.

\begin{proposition}[existence at the entry stage, conditional]\label{he:prop:exist}
Fix $\Delta$ and $N\ge2$. Suppose that for every $p\in(0,1]$ a
continuation equilibrium of the trading game with commonly known entry
probability $p$ is selected, that the selection at $p=1$ is the
known-count equilibrium, and that the entrant's value $W(p)$ of the
selection is continuous on $(0,1]$. Then $W(p)\to\infty$ as
$p\downarrow0$, and:
if $k\le\pi_N(\Delta)$, $p=1$ is a symmetric equilibrium; if
$k>\pi_N(\Delta)$, there is $p^*\in(0,1)$ with $W(p^*)=k$, and every
such root is a symmetric hidden-entry equilibrium. All such equilibria
satisfy the bounds of Theorems \ref{he:thm:frontier}, \ref{he:thm:entry} and
\ref{he:thm:floor}.
\end{proposition}
\begin{proof}
An entrant's equilibrium strategy is a best response, so $W(p)$ is at
least the value of the test strategy of Theorem \ref{he:thm:entry}(2),
which at fixed $\Delta$ and $J=1$ equals at least
$s\sqrt{\Sigma_0}\,q\,\theta_1[1-m_\rho m_{\rho'}x_N(p)^{1/\rho'}(1-\rho(\rho-1)\theta_1^2)^{-(\rho+1)/(2\rho)}]$;
letting $p\downarrow0$, then $\rho\downarrow1$ and $\theta_1\to\infty$
shows $W(p)\to\infty$. $W(1)=\pi_N$. The intermediate value theorem
gives the root, and at a root entrants and non-entrants are
indifferent.
\end{proof}

\begin{remark}\label{he:rem:exist}
The hypothesis of Proposition \ref{he:prop:exist} is not verified for
unrestricted strategies. For $p\in(0,1)$ the market maker's posterior
is a mixture, the price is a nonlinear functional of the flow history,
an entrant learns about the presence of rivals from the flows, and
best responses are not linear. Existence and continuity of the
continuation equilibrium in unrestricted strategies are not proved for
$N\ge2$; for one potential insider and one auction existence at each
$p$ is Theorem~\ref{hu:thm:one}, and continuity is not proved there
either. The bounds of this section do not depend on them: they hold for every
equilibrium that exists. In the compact strategy class of
Section~\ref{mod:dh2} the hypothesis is not needed, because
Theorem~\ref{dh2:thm:exist} obtains the entry probability and the
trading strategies from one fixed point.
\end{remark}

\subsection{The price error under hidden entry}

\begin{theorem}[universal floor]\label{he:thm:floor}
For $z>0$ let $U_{\max}(z):=\sup\{U\in[0,1]:\Phi(U)\ge zU\}\in(0,1)$ and
$V_{\min}(z):=1-U_{\max}(z)$.
\begin{enumerate}
\item In every entry-rational profile with hidden entry, in particular
 in every hidden-entry equilibrium, symmetric or not, with any pool,
 any $\Delta>0$, any admissible trading strategies and any restriction
 on the strategies or on the number of auctions,
 \[
  \Vbar\ \ge\ V_{\min}(z)>0 .
 \]
 $V_{\min}$ is nondecreasing, $V_{\min}(z)\ge1-2/z^2$, and
 $V_{\min}(z)\to0$ as $z\downarrow0$.
\item In a symmetric entry-rational profile with pool $N$,
 \[
  \Vbar\ \ge\ \Bigl(1-\frac{\Phi(1-\Vbar)}{N z}\Bigr)_+^{N}\ \ge\ \Bigl(1-\frac1{Nz}\Bigr)_+^N ,
 \]
 and in the Poisson pool
 $\Vbar\ge\exp\bigl(-\Phi(1-\Vbar)/z\bigr)\ge e^{-1/z}$. Each implicit
 inequality holds trivially at $\Vbar=1$, because $\Phi(0)=0$; its
 content is that $\Vbar$ is at least the infimum of the set of its
 solutions in $[0,1]$, for the pool $N$ the number
 $V^{\mathrm{pool}}_N(z):=\inf\{V\in[0,1]:V\ge(1-\Phi(1-V)/(Nz))_+^N\}$.
 Corollary~\ref{hu:cor:floor} gives a larger floor $L_N(z)$.
\item In every entry-rational profile with $\E[n]>0$,
 $V_-(\E[n]z)\le\Vbar\le V_+(\E[n]z)$, with $V_\pm$ as in
 Remark~\ref{he:rem:band}. In particular $\Vbar<1$, and
 $\Vbar\to\tfrac13$ along any sequence of such profiles with
 $\E[n]\,z\to1$.
\end{enumerate}
\end{theorem}
\begin{proof}
(1) By Theorem~\ref{he:thm:entry}(1), $\E[n]\,z\le\Phi(U)$. If
$\E[n]\ge1$ then $zU\le z\le\Phi(U)$. If $\E[n]<1$, Lemma
\ref{he:lem:abs} gives $U\le\E[n]$ and again $zU\le\Phi(U)$. By Theorem
\ref{he:thm:frontier}(4) the set $\{U:\Phi(U)\ge zU\}$ is an interval
$[0,U_{\max}(z)]$ with $0<U_{\max}(z)<1$. It shrinks as $z$ grows. The
bound $\Phi(U)\le\sqrt{2U}$ gives $U_{\max}\le2/z^2$, and
$\Phi>0$ on $(0,1)$ gives $U_{\max}(z)\to1$ as $z\downarrow0$. The
argument uses only Lemmas~\ref{he:lem:M} to~\ref{he:lem:abs} and entry
rationality.
(2) Combine Lemma \ref{he:lem:abs} with $Np\,z\le\Phi(U)\le1$, and in
the Poisson pool with $\mu z\le\Phi(U)$.
(3) is Theorem \ref{he:thm:entry}(1) and Remark \ref{he:rem:band}.
\end{proof}

\begin{proposition}[explicit ceiling on the error]\label{he:prop:ceil}
In a symmetric hidden-entry equilibrium with $p<1$, for all $J\ge1$
and $\theta_1,\dots,\theta_J\ge0$ with $2B_J<1$,
$B_j=\sum_{i\le j}\theta_i^2$,
\begin{equation}\label{he:eq:ceil}
 z\ \ge\ \sqrt{2D}\,\Bigl[\sum_{j\le J}q^j\theta_j
 -\Bigl(\frac{U}{(1-p)(1-q)}\Bigr)^{1/2}\Bigl(\sum_{j\le J}q^j\theta_j^2(1-2B_j)^{-3/2}\Bigr)^{1/2}\Bigr],
\end{equation}
and in a Poisson-pool equilibrium the same holds without the factor
$1-p$. Consequently, with
\[
 u_*(z):=\sup_{\substack{b,\bar\tau>0\\2b^2\bar\tau<1}}
 \frac{\bigl(1-e^{-\bar\tau}-z/(\sqrt2\,b)\bigr)_+^2}{\int_0^{\bar\tau}e^{-\tau}(1-2b^2\tau)^{-3/2}d\tau},
\]
which is positive if and only if
$z<z_0:=\max_{\bar\tau>0}(1-e^{-\bar\tau})/\sqrt{\bar\tau}=0.6382\ldots$,
every sequence of symmetric equilibria with $p_\Delta<1$ and
$\Delta\downarrow0$ at fixed $z$ satisfies
$\liminf U/(1-p_\Delta)\ge u_*(z)$; in the Poisson pool
\[
 \limsup_{\Delta\downarrow0}\Vbar\ \le\ 1-u_*(z).
\]
\end{proposition}
\begin{proof}
Repeat the proof of Theorem \ref{he:thm:entry}(2) with $\rho=\rho'=2$, but
keep the price norm:
$(\E^\circ[\hat v^2\mathcal L_j^2])^{1/2}=(1-2B_j)^{-3/4}$ and
$\E^\circ[\hat p_j^2]\le\E[\hat p_j^2]/(1-p)=\bar a_j/(1-p)$ with
$\bar a_j:=\sum_{i\le j}a_i$. By the Cauchy--Schwarz inequality over $j$
with weights $q^j$,
\[
 \sum_{j\le J}q^j\theta_j(1-2B_j)^{-3/4}\sqrt{\bar a_j}
 \le\Bigl(\sum_{j\ge1}q^j\bar a_j\Bigr)^{1/2}\Bigl(\sum_{j\le J}q^j\theta_j^2(1-2B_j)^{-3/2}\Bigr)^{1/2},
\]
and $\sum_{j\ge1}q^j\bar a_j=\sum_ia_iq^i/(1-q)=U/(1-q)$ by Lemma
\ref{he:lem:U}. This is \eqref{he:eq:ceil}. With $\theta_j=b\sqrt D$ and
$J=\lfloor\bar\tau/D\rfloor$ the sums are Riemann sums, $D/(1-q)\to1$,
and the limit inequality is
$z\ge\sqrt2\,b\,[1-e^{-\bar\tau}-\sqrt{\bar U}\,(\int_0^{\bar\tau}e^{-\tau}(1-2b^2\tau)^{-3/2}d\tau)^{1/2}]$
for every limit point $\bar U$ of $U/(1-p_\Delta)$. The supremum of
$\sqrt2\,b(1-e^{-\bar\tau})$ under $2b^2\bar\tau<1$ is $z_0$.
\end{proof}

\begin{corollary}[cheap information in the Poisson pool]\label{he:cor:cheap}
$u_*(z)\to1$ as $z\downarrow0$. Hence, in the Poisson pool,
\[
 \lim_{z\downarrow0}\ \limsup_{\Delta\downarrow0}\ \sup\Vbar=0 ,
\]
the supremum being over all Poisson-pool equilibria at $(z,\Delta)$;
with Theorem \ref{he:thm:floor},
$V_{\min}(z)\le\liminf\Vbar\le\limsup\Vbar\le1-u_*(z)$ for
$z<z_0$.
\end{corollary}
\begin{proof}
Take $\bar\tau=1/(4b^2)$ and $b=\sqrt z$. Then $z/(\sqrt2b)\to0$,
$1-e^{-\bar\tau}\to1$, and the integrand of the denominator is bounded
by $2^{3/2}e^{-\tau}$ and converges pointwise to $e^{-\tau}$, so the
denominator tends to $1$.
\end{proof}

\begin{corollary}[the constant one third under hidden entry]\label{he:cor:third}
Fix $z=k/\Gmax$ and let $\Delta\downarrow0$ under hidden entry with a
pool $N\ge2$.
\begin{enumerate}
\item \emph{No equilibrium constant.} For $z\in(0,1)$ and small
 $\Delta$ the one-insider profile is not an equilibrium in the linear
 class, no equilibrium in the linear class has a deterministic count,
 and the limiting error of a symmetric equilibrium is confined to
 \[
  \max\Bigl\{V_{\min}(z),\ \bigl(1-\tfrac1{Nz}\bigr)_+^N\Bigr\}\ \le\ \liminf\Vbar\ \le\ \limsup\Vbar\ \le\ V_+\bigl(\bar e_N(z)\bigr)<1 ,
 \]
 with $\bar e_N(z):=\min\{1,\,z\,N\,p_{\min}(z;N)\}$, a band that
 depends on $z$ and on $N$. Whenever a sequence of symmetric
 equilibria exists, $z\,N\,p_{\min}(z;N)\le1$ and the minimum is not
 needed; it keeps the argument inside the domain $(0,1]$ of $V_+$
 otherwise. Theorem~\ref{hu:thm:band} narrows the band at both ends.
\item \emph{No vanishing error.} $\Vbar\ge V_{\min}(z)>0$
 uniformly in $\Delta$, in the pool and in the equilibrium. A
 vanishing error in the fast-trading limit requires $k/\Gmax\to0$, as
 under observable entry; in the Poisson pool this condition is also
 sufficient (Corollary \ref{he:cor:cheap}), and there the error is
 below $\tfrac13$ for all sufficiently small costs, for instance
 $\limsup\Vbar\le0.2368$ at $z=0.02$.
\item \emph{Errors above one third.} If $(1-\tfrac1{Nz})_+^N>\tfrac13$,
 that is if $z>1/\bigl(N(1-3^{-1/N})\bigr)$, the error of every
 symmetric equilibrium is strictly above $\tfrac13$ for every $\Delta$.
 The threshold is below $1$ for $N\ge6$, it is $1/\ln3$ in the Poisson
 pool, and it is at most $1.1831$ for every $N\ge2$. For small pools
 Corollary~\ref{hu:cor:floor} lowers it: for $N=2$ to
 $(1+\sqrt3)/(2\sqrt2)=0.9660$ in closed form and to $0.743$ by
 numerical evaluation of the floor $L_2$, and for $N=3$ to $0.8876$
 and $0.662$ (Section~\ref{hu:sec:bandnum}).
\item \emph{The full-rent error.} $\tfrac13$ is the only value of
 $\Vbar$ at which the informed can collect the whole ceiling $\Gmax$,
 and
 $|\Vbar-\tfrac13|\le\tfrac23\sqrt{\delta}\,(1+O(\sqrt\delta))$ with
 $\delta=1-\E[n]\,z$ the share of the ceiling that is not collected by
 entrants in a symmetric mixed equilibrium.
\item \emph{Costs above the ceiling.} For $z\ge1$ observable entry
 gives $n=0$ and $\Vbar=1$; every hidden-entry equilibrium has
 $0<\E[n]\le\min\{1/z,2/z^2\}$ and $V_{\min}(z)\le\Vbar<1$.
\end{enumerate}
\end{corollary}
\begin{proof}
(1) is Theorem~\ref{he:thm:nopure}(3), Theorem~\ref{he:thm:floor} and
Theorem~\ref{he:thm:entry}(3): $V_+$ is nonincreasing and continuous,
and $\E[n]=Np_\Delta$ with $\liminf p_\Delta\ge p_{\min}$, while
$z\,N\,p_\Delta\le1$ for every $\Delta$ by
Theorem~\ref{he:thm:entry}(1). (2) is
Theorem~\ref{he:thm:floor}(1) and Corollary~\ref{he:cor:cheap}; the
value at $z=0.02$ is $1-u_*(0.02)$ from Section~\ref{he:sec:num}.
(3) is Theorem~\ref{he:thm:floor}(2); the threshold decreases in $N$
from $1/(2(1-3^{-1/2}))=1.18301\ldots$ at $N=2$ to $1/\ln3$, and equals
$0.9961$ at $N=6$. (4) is Theorem~\ref{he:thm:frontier}(3) and
Remark~\ref{he:rem:band}. (5) is Theorem~\ref{he:thm:nopure}(1),
Theorem~\ref{he:thm:entry}(1) and Theorem~\ref{he:thm:floor}.
\end{proof}

\begin{remark}[order of limits]
At fixed $\Delta$ and $k\le\pi_N(\Delta)$ full entry is a hidden-entry
equilibrium in the linear class, because a count that is deterministic
and maximal leaves nothing to hide; its error is $f_N(q)=O(\Delta)$
for $N\ge2$. Hence
$\lim_{\Delta\downarrow0}\lim_{k\downarrow0}\Vbar=0$ along this
selection, while at every fixed $z>0$,
$\liminf_{\Delta\downarrow0}\Vbar\ge V_{\min}(z)>0$. In the Poisson pool
$\lim_{z\downarrow0}\limsup_{\Delta\downarrow0}\Vbar=0$ by Corollary
\ref{he:cor:cheap}, so the two orders agree at zero cost and differ at
every positive cost. For a finite pool Proposition \ref{he:prop:ceil}
bounds $U/(1-p)$ only, and the same conclusion would require that $p$
stay away from one; this is not proved.
\end{remark}

\subsection{Numerical illustration}\label{he:sec:num}

All numbers in this subsection come from a numerical check in the
companion repository. The values of $\Phi$, of the floors and of the
thresholds are evaluations of the formulas above. The statements about
computed profiles are numerical observations and are not theorems.

\paragraph{Thresholds.}
Table \ref{he:tab:thr} gives the known-count profits and the profit of the
unanticipated entrant. Since $\max_D\pi_2/\Gmax=0.288314$ (attained at
$D=0.1875$), for $z>0.2884$ the condition $\pi_2<k$ holds at every
$\Delta$ and the region \eqref{he:eq:mixregion} is $D<D_{\mathrm{hid}}(z)$,
where $\pi_{\mathrm{dev}}(D_{\mathrm{hid}})=k$:
$D_{\mathrm{hid}}=0.096392,\,0.017841,\,0.002591$ at
$z=0.5,\,0.75,\,0.9$ (the leading-order value $(1-z)^2/4$ is
accurate only near $z=1$). At $z=0.25$ the upper condition holds for
$D<0.384778$ and the lower condition $\pi_2<k$ must be checked
separately.

\begin{table}[ht]\centering\small
\begin{tabular}{rrrrrr}
\toprule
$D$ & $\pi_1/\Gmax$ & $\pi_2/\Gmax$ & $\pi_{\mathrm{dev}}/\Gmax$ & window in $z$ & width$/(2\sqrt D)$\\
\midrule
$1/4$ & 0.732608 & 0.284566 & 0.326018 & $[0.3260,\,0.7326]$ & 0.4066\\
$1/16$ & 0.916009 & 0.246569 & 0.574463 & $[0.5745,\,0.9160]$ & 0.6831\\
$1/64$ & 0.977265 & 0.150256 & 0.764643 & $[0.7646,\,0.9773]$ & 0.8505\\
$1/256$ & 0.994186 & 0.079559 & 0.877882 & $[0.8779,\,0.9942]$ & 0.9304\\
$1/1024$ & 0.998538 & 0.040379 & 0.938108 & $[0.9381,\,0.9985]$ & 0.9669\\
\bottomrule
\end{tabular}
\caption{Known-count profits and the set of normalized costs at which
the one-insider profile is a hidden-entry equilibrium in the linear
class.}\label{he:tab:thr}
\end{table}

\paragraph{Frontier and floors.}
Table \ref{he:tab:phi} lists $\Phi$, the band $[V_-,V_+]$ and the floors
of Theorem \ref{he:thm:floor}. The exact finite-$\Delta$ frontier
$\Psi_q(U):=\sqrt{2D}\max\{\sum q^j\sqrt{a_j}:\sum a_j\le1,\sum q^ja_j=U\}$
lies below $\Phi(U)$ in every case computed and approaches it as $D$
falls (for instance $\Psi_q(\tfrac23)=0.85369,\,0.96786,\,0.99214$ at
$D=\tfrac14,\tfrac1{16},\tfrac1{64}$), and
$\max_U\Psi_q(U)=G_\Delta/\Gmax$. The floor of the pool $N$ exceeds
$\tfrac13$ if and only if $z>1/\bigl(N(1-3^{-1/N})\bigr)$, that is
$z>1.1830,\,1.0871,\,1.0139,\,0.9612$ for $N=2,3,5,10$, and
$z>1/\ln3=0.9102$ for the Poisson pool.

\begin{table}[ht]\centering\small
\begin{tabular}{rr@{\qquad}rrr@{\qquad}rrrrr}
\toprule
$U$ & $\Phi(U)$ & $e$ & $V_-(e)$ & $V_+(e)$ & $z$ & $V_{\min}(z)$ & $N=2$ & $N=5$ & Poisson\\
\midrule
0.05 & 0.316228 & 0.50 & 0.024258 & 0.874984 & 0.25 & 0.004249 & 0.01686 & 0.03920 & 0.06175\\
0.20 & 0.631601 & 0.80 & 0.096861 & 0.671966 & 0.50 & 0.022818 & 0.07206 & 0.12339 & 0.16145\\
0.50 & 0.946640 & 0.90 & 0.152304 & 0.566625 & 0.75 & 0.063467 & 0.15683 & 0.22441 & 0.26738\\
$2/3$ & 1.000000 & 0.95 & 0.198745 & 0.494328 & 0.90 & 0.100835 & 0.21609 & 0.28674 & 0.32921\\
0.80 & 0.951047 & 0.99 & 0.269442 & 0.402548 & 1.00 & 0.131352 & 0.25727 & 0.32771 & 0.36889\\
0.90 & 0.807338 & 0.999 & 0.312522 & 0.354678 & 1.50 & 0.333333 & 0.45834 & 0.51232 & 0.54199\\
0.99 & 0.353861 & & & & 2.00 & 0.539841 & 0.61815 & 0.65111 & 0.66936\\
\bottomrule
\end{tabular}
\caption{The frontier $\Phi$; the band $V_\pm(e)$ with $e=\E[n]z$; the
universal floor $V_{\min}$ and, in the last three columns, the pool
floors of Theorem \ref{he:thm:floor}(2), obtained as the smallest
solution of the implicit inequality, located by a scan upward from
zero. The value $1$ always solves the inequality, and the iteration of
its right-hand side started at $0$ returns this trivial solution in one
step.}\label{he:tab:phi}
\end{table}

\paragraph{Entry bounds.}
Table \ref{he:tab:pmin} gives the lower bounds of Theorem
\ref{he:thm:entry}(3) together with the upper bound $1/z$ on $\E[n]$. The
supremum defining $F$ is evaluated by numerical optimization, which can
only underestimate $F$ and therefore $x_{\min}$, so the entries are
valid lower bounds up to quadrature error. The lower bound is far from
the upper bound for costs that are not small. For $N=2$ the column
agrees with the table of Section~\ref{sec:law3-boundary}.

\begin{table}[ht]\centering\small
\begin{tabular}{rrrrrr}
\toprule
$z$ & $x_{\min}(z)$ & $p_{\min}$, $N=2$ & $N\,p_{\min}$, $N=10$ & $\mu_{\min}$, Poisson & $1/z$\\
\midrule
0.05 & 0.608549 & 0.259008 & 0.78927 & 0.93789 & 20\\
0.10 & 0.432252 & 0.193038 & 0.51401 & 0.56608 & 10\\
0.25 & 0.163123 & 0.078241 & 0.17319 & 0.17808 & 4\\
0.50 & 0.025811 & 0.012822 & 0.026046 & 0.026149 & 2\\
0.75 & 0.002519 & 0.001259 & 0.002521 & 0.002522 & 1.333\\
1.00 & 0.000134 & 0.0000668 & 0.0001336 & 0.0001336 & 1\\
\bottomrule
\end{tabular}
\caption{Bounds on the expected number of entrants in the fast-trading
limit: lower bounds from Theorem \ref{he:thm:entry}(3), upper bound
$1/z$ from Theorem \ref{he:thm:entry}(1).}\label{he:tab:pmin}
\end{table}

\paragraph{The explicit ceiling.}
The function $u_*$ of Proposition \ref{he:prop:ceil} and the resulting
interval for the limiting error in the Poisson pool (lower end from
Theorem \ref{he:thm:floor}(2)) are
\[
\begin{array}{r|rrrrrrr}
 z & 0.02 & 0.05 & 0.10 & 0.25 & 0.40 & 0.50 & 0.60\\\hline
 u_*(z) & 0.7632 & 0.5894 & 0.4038 & 0.1306 & 0.0308 & 0.0070 & 0.0003\\
 \text{lower end} & 0.0011 & 0.0050 & 0.0152 & 0.0618 & 0.1199 & 0.1615 & 0.2039\\
 \text{upper end} & 0.2368 & 0.4106 & 0.5962 & 0.8694 & 0.9692 & 0.9930 & 0.9997\\
 V_\infty(z) & 0.0461 & 0.0999 & 0.1768 & 0.3655 & 0.5222 & 0.6155 & 0.7022
\end{array}
\]
and $u_*(10^{-3})=0.9660$, $u_*(10^{-4})=0.9926$. The last row is the
observable-entry Poisson limit $V_\infty(z)=z(1-\tfrac13\ln z)$ of
\eqref{eq:law3-VN}; it lies inside the interval in every column, so
these bounds do not rank hidden against observable mixed entry. The
finite-$\Delta$ inequality \eqref{he:eq:ceil} gives the lower bounds
$0.2741$, $0.3674$, $0.3944$ on $U$ at $z=0.1$ and
$D=\tfrac14,\tfrac1{16},\tfrac1{64}$ in the Poisson pool, against the
limit $u_*(0.1)=0.4038$.

\paragraph{Linear strategies with exact Bayesian pricing.}
To see where an equilibrium may sit inside the bands we compute
profiles in which entrants submit
$x_{i,t}=\theta_t(v-p_{t-1})$ with
$\ln\theta_t$ a polynomial of degree $K-1$ in $\nu t\Delta$; $K=2$ is
the functional form of \eqref{he:eq:known}. The market maker's
posterior on $(v,n)$ is then an exact Gaussian mixture with $N+1$
components and the sufficient statistics
$\sum\theta_j^2$, $\sum\theta_jy_j$, $\sum\theta_j^2p_{j-1}$,
$\sum\theta_j^2p_{j-1}^2$, $\sum\theta_jy_jp_{j-1}$, and the price is
its mean; no approximation of Bayes' rule is involved. The $K$
coefficients are determined by the $K$ first-order conditions of an
entrant who may choose other coefficients against the given profile and
pricing rule. We call a solution a \emph{stationary profile}. At $p=1$
it reproduces \eqref{he:eq:known} (for $N=2$, $D=\tfrac14$, $K=2$ the
solver returns $(-0.9875,1.6227)$ against the exact
$(-0.9870,1.6219)$), and the simulated known-count profits and errors
agree with \eqref{he:eq:known} within Monte Carlo error. Table
\ref{he:tab:lin} reports the entrant's value $W(p)$ and the error for
$N=2$ and $K=2$. In every cell the identities of Lemmas
\ref{he:lem:M} to \ref{he:lem:abs} and the inequality
\eqref{he:eq:frontier} hold within Monte Carlo error.

\begin{table}[ht]\centering\small
\begin{tabular}{r@{\quad}rr@{\quad}rr@{\quad}rr@{\quad}rr}
\toprule
 & \multicolumn{2}{c}{$D=1/4$} & \multicolumn{2}{c}{$D=1/16$} & \multicolumn{2}{c}{$D=1/64$} & \multicolumn{2}{c}{$D=1/256$}\\
$p$ & $W/\Gmax$ & $\Vbar$ & $W/\Gmax$ & $\Vbar$ & $W/\Gmax$ & $\Vbar$ & $W/\Gmax$ & $\Vbar$\\
\midrule
1.00 & 0.2852 & 0.3386 & 0.2468 & 0.1140 & 0.1508 & 0.0319 & 0.0796 & 0.0082\\
0.90 & 0.3412 & 0.3811 & 0.3546 & 0.1606 & 0.2802 & 0.0657 & 0.2372 & 0.0370\\
0.80 & 0.3963 & 0.4352 & 0.4568 & 0.2364 & 0.4418 & 0.1506 & 0.4162 & 0.1185\\
0.70 & 0.4535 & 0.4970 & 0.5495 & 0.3272 & 0.5695 & 0.2588 & 0.5694 & 0.2360\\
0.60 & 0.5157 & 0.5641 & 0.6385 & 0.4234 & 0.6757 & 0.3695 & 0.6840 & 0.3523\\
0.50 & 0.5866 & 0.6347 & 0.7324 & 0.5212 & 0.7805 & 0.4791 & 0.7934 & 0.4663\\
0.40 & 0.6710 & 0.7078 & 0.8394 & 0.6194 & 0.8962 & 0.5874 & 0.9123 & 0.5782\\
0.30 & 0.7763 & 0.7823 & 0.9695 & 0.7174 & 1.0343 & 0.6945 & 1.0529 & 0.6883\\
0.20 & 0.9166 & 0.8573 & 1.1390 & 0.8146 & 1.2118 & 0.8000 & 1.2328 & 0.7963\\
0.10 & 1.1298 & 0.9312 & 1.3913 & 0.9100 & 1.4738 & 0.9029 & & \\
0.05 & 1.3100 & 0.9668 & 1.6022 & 0.9563 & 1.6923 & 0.9526 & & \\
\bottomrule
\end{tabular}
\caption{Stationary linear-strategy profiles under hidden entry,
$N=2$, $K=2$, exact Bayesian pricing ($2\times10^5$ simulated lots per
cell, $6.4\times10^4$ at $D=1/256$). Standard errors are at most
$0.006$. The row $p=1$ at $D=1/256$ is the exact value
\eqref{he:eq:known}; at $p=0.9$, $D=1/256$ the solver did not
converge. Blank cells were not computed.}\label{he:tab:lin}
\end{table}

\paragraph{Properties of the computed profiles.}
(a) $W(p)$ is decreasing in $p$, exceeds the ceiling $\Gmax$ for small
$p$ (a rarely present insider faces a market maker who discounts the
flow; the ceiling binds the total $\Pi=2pW$, not $W$), and equals
$\pi_2$ at $p=1$, in line with Proposition
\ref{he:prop:exist}; the entry condition $W(p^*)=k$ has a unique root in
the tabulated range. (b) The values are insensitive to the degree of
the family: at $D=\tfrac1{16}$ and $p=0.5$ the pair $(W/\Gmax,\Vbar)$
is $(0.7324,0.5212)$ for $K=2$, $(0.7339,0.5191)$ for $K=3$ and
$(0.7340,0.5185)$ for $K=4$; at $p=0.3$ it is $(0.9695,0.7174)$,
$(0.9718,0.7163)$, $(0.9723,0.7160)$. (c) For $p\le0.6$ the columns settle as
$D$ falls: the successive changes of $\Vbar$ at $p=0.5$ are
$-0.114$, $-0.042$, $-0.013$. (d) For $0.3\le p\le0.9$ the collected
share of the ceiling, $\E[n]z=2pW/\Gmax$, lies between $0.42$ and
$0.83$, and it is smaller outside that range: in these profiles the
rent is neither fully dissipated nor fully collected, and the error is
correspondingly away from $\tfrac13$ on both sides.

Reading the entry condition off the column $D=1/256$ gives, for
example,
\[
\begin{array}{r|rrrrr}
 z & 0.75 & 0.80 & 0.90 & 1.00 & 1.20\\\hline
 p^* & 0.54 & 0.49 & 0.41 & 0.34 & 0.22\\
 \E[n] & 1.08 & 0.99 & 0.82 & 0.67 & 0.43\\
 \Vbar & 0.42 & 0.47 & 0.57 & 0.65 & 0.78
\end{array}
\]
all inside the bands of Theorems \ref{he:thm:entry} and \ref{he:thm:floor}
and above the floors, including the sharper floor $L_2$ of
Corollary~\ref{hu:cor:floor} ($0.339$ at $z=0.75$ and $0.518$ at
$z=1$). At $z=0.75$ the observable mixed value is
$V_2(z)=0.6875$ and the observable pure value is $\tfrac13$; at $z\ge1$
observable entry gives no insider and $\Vbar=1$. For $N=3$,
$D=\tfrac1{16}$ and $p=0.1,0.2,\dots,0.6$ the stationary
values of $W/\Gmax$ are $1.225$, $0.936$, $0.747$, $0.603$, $0.484$,
$0.377$ and those of $\Vbar$ are $0.864$, $0.725$, $0.589$, $0.461$,
$0.344$, $0.244$. For $N=3$ the stationary points with $p\ge0.4$ are
saddle points of the entrant's problem within the family, and no
further deviation tests were run.

\paragraph{Distance of the computed profiles from equilibria.}
Stationarity in $K$ parameters does not make a profile an equilibrium.
We measure the gain of a deviating entrant in several directions: the
best deviation found in the family with $K$ and with $K+1$
coefficients, each coefficient restricted to a box of half-width $1$ or
$4$ around the profile; an order scaled by
$\exp(\varkappa(\chi_t-p))$, where $\chi_t$ is the entrant's exact
posterior probability that the rival is present and $\varkappa$ is a
free coefficient; and withholding trade
in the first one, two or four auctions. Withholding loses for
$D\ge\tfrac1{16}$ and gains at most $0.002\,\Gmax$ at $D=\tfrac1{64}$.
Table \ref{he:tab:expl} gives the largest gain found over the other
tests, in units of $\Gmax$. The optimizer can stop at local maxima, so
all entries are lower bounds on the true gain from deviating.

\begin{table}[ht]\centering\small
\begin{tabular}{rrrrr}
\toprule
$D$ & $p$ & $W/\Gmax$ & largest gain, $K=2$ & largest gain, $K=3$\\
\midrule
$1/4$ & 0.3 & 0.776 & 0.0039 & 0.0004\\
$1/4$ & 0.5 & 0.587 & 0.0058 & 0.0005\\
$1/4$ & 0.8 & 0.396 & 0.014 & 0.0009\\
$1/16$ & 0.3 & 0.970 & 0.013 & 0.0020\\
$1/16$ & 0.5 & 0.732 & 0.045 & 0.0052\\
$1/16$ & 0.6 & 0.639 & 0.075 & 0.017\\
$1/16$ & 0.7 & 0.550 & 0.26 & 0.17\\
$1/16$ & 0.8 & 0.457 & 7.1 & 4.1\\
$1/64$ & 0.3 & 1.034 & 0.027 & 0.0072\\
$1/64$ & 0.5 & 0.781 & 0.119 & 0.022\\
$1/64$ & 0.7 & 0.570 & 5.0 & \\
$1/256$ & 0.3 & 1.053 & 0.0070 & \\
$1/256$ & 0.5 & 0.793 & 0.029 & \\
$1/256$ & 0.6 & 0.684 & 0.10 & \\
$1/256$ & 0.7 & 0.569 & 6.0 & \\
$1/256$ & 0.8 & 0.416 & 196 & \\
\bottomrule
\end{tabular}
\caption{Largest gain found for a deviating entrant, $N=2$, in units
of $\Gmax$. At $D=1/256$ only the family with one more coefficient was
tested. Blank cells were not computed.}\label{he:tab:expl}
\end{table}

The table separates two regimes. For $p\le0.5$ the stationary profiles
with $K=3$ are approximate equilibria with respect to the tested
deviations: the largest gain is below $3$ per cent of the entrant's
value for $D\ge\tfrac1{64}$, and $W$ and $\Vbar$ do not move with $K$.
The relative gain at $p=0.5$ nevertheless rises as $D$ falls
($0.1$, $0.7$ and $2.8$ per cent at $D=\tfrac14,\tfrac1{16},\tfrac1{64}$), so
uniformity in $\Delta$ is not established, and the profiles with $K=4$
are less stable than those with $K=3$ (the solver finds critical points
that are not maxima within their own family). With these
reservations, for costs $z\gtrsim0.8$ the numbers of Table
\ref{he:tab:lin} indicate an error strictly between the floor and one
and above $\tfrac13$ (about $0.47$ at $z=0.8$ and $0.65$ at
$z=1$). For $p\ge0.7$ the gains exceed the entrant's value as $D$
falls, and they are not removed by enlarging the family: the profile is
not close to an equilibrium, and the boundary of this regime moves to
smaller $p$ as $D$ decreases ($p=0.8$ at $D=\tfrac1{16}$, $p=0.7$ at
$D=\tfrac1{64}$ and $\tfrac1{256}$). The stability of $W$ and $\Vbar$ in
$K$ holds in this regime as well and is therefore no evidence of
equilibrium. The magnitudes of the
large gains depend on the numerical cap on $\theta_t$ and on the
horizon; their existence does not.

\paragraph{A heuristic for the failure, and a conjecture.}
Let the entrant abstain until auction
$t_0$ and then submit the single order $\theta_{t_0}(v-p_{t_0-1})$.
With probability $(1-p)^{N-1}$ no rival is present and the market
maker has so far seen noise only; it then believes that either nobody
entered or the value is close to the current price, with a precision
that grows like $\sum_{j<t_0}\theta_j^2$. The late order shifts the
belief to $n\ge1$, but for a geometric intensity with ratio
$\theta_{t+1}/\theta_t=\varrho^{-1/2}$ the price moves only by about
the fraction $(1-\varrho)/m$ of the gap under the hypothesis $n=m$,
so that the deviation earns a positive multiple of $q^{t_0}\theta_{t_0}$.
In the simulations the ratio of the gain to $q^{t_0}\theta_{t_0}$
settles at $0.66$, $0.17$ and $0.07$ for $(D,p)=(\tfrac1{16},0.3)$,
$(\tfrac1{16},0.8)$, $(\tfrac1{16},0.9)$, close to the heuristic value
$(1-p)\bigl(1-(1-\varrho)\E[1/m]\bigr)$. On this heuristic the gain is
unbounded in $t_0$ whenever $q^t\theta_t\to\infty$, that is whenever
the intensity grows faster than $e^{\nu t\Delta}$. In Table
\ref{he:tab:lin} this is the case exactly in the cells of the second
regime (the fitted growth rate per unit of $\nu t\Delta$ at $D=1/256$
is $0.84$, $1.06$, $1.52$, $3.09$ at $p=0.5,\,0.6,\,0.7,\,0.8$). With a
known count the rival is always present and reveals the value, which
is why \eqref{he:eq:known} with $m\ge2$ is immune although its
intensity grows at the rate $-\ln r_m/(2D)$. The argument of this
paragraph is not a proof. It suggests the following conjecture: for
$p<1$, no symmetric hidden-entry equilibrium in which entrants trade
$\theta_t(v-p_{t-1})$ with deterministic $\theta_t$ has
$\limsup_tq^t\theta_t=\infty$. If the conjecture holds, equilibrium
intensities under hidden entry are bounded by the monopoly growth
rate. The cells of Table \ref{he:tab:lin} with
$p\ge0.7$, and hence every value of $p^*$ and $\Vbar$ implied for
$z\lesssim0.6$, should not be read as equilibrium values. Whether an
equilibrium with such entry probabilities exists for small $\Delta$, or
whether equilibrium entry stays below a critical probability as
$\Delta\downarrow0$, is not settled by these computations.
\par\endgroup

% ===== module dh2 =====
\begingroup
\providecommand{\E}{}\renewcommand{\E}{\mathbb E}
\providecommand{\Prob}{}\renewcommand{\Prob}{\mathbb P}
\providecommand{\R}{}\renewcommand{\R}{\mathbb R}
\providecommand{\F}{}\renewcommand{\F}{\mathcal F}
\providecommand{\Gmax}{}\renewcommand{\Gmax}{G_{\max}}
\providecommand{\Vbar}{}\renewcommand{\Vbar}{\bar V}
\section{Dynamic hidden entry with two potential insiders}\label{mod:dh2}

Section~\ref{mod:he} gives necessary conditions for hidden-entry
equilibria and does not prove their existence
(Remark~\ref{he:rem:exist}). This section takes $N=2$. It writes the
exact Bayesian recursion for the market maker's belief over the number
of insiders and the value, and the insider's Bellman equation with its
private belief about the rival. It proves that a symmetric equilibrium
exists, including the entry probability, for every finite or infinite
number of auctions, when orders and deviations are restricted to a
compact class of bounded Lipschitz strategies with mixing. An example
shows that the outcome is not continuous in the weak topology on
randomized strategies, which is why the proof does not extend to
unrestricted strategies as it stands. The floor of
Theorem~\ref{he:thm:floor} applies to the equilibria so obtained.

\subsection{Model}
The model is that of Section~\ref{he:sec:model} with $N=2$ and two
changes. First, there are $T$ auctions, $T\in\{1,2,\dots\}\cup\{\infty\}$;
after auction $T$ there is no more trading and the price stays at
$p_T$ until the announcement. In this section $T$ is a number of
auctions and not a time. Second, an entrant's private randomization is
drawn once, before trading: a pure strategy is a sequence of maps
$x_{i,t}=\xi_t(v,y^{t-1})$, $y^{t-1}=(y_1,\dots,y_{t-1})$, and a mixed
strategy is a probability measure on pure strategies. Each potential
insider enters with probability $p$, independently of the other and of
$(v,u)$. An entrant's gain is
$W_i=\sum_{t\le T}q^t\E[x_{i,t}(v-p_t)]$. By the paragraph on a finite
number of auctions in Section~\ref{mod:he},
\[
 \Vbar=(1-q)\sum_{t<T}q^t\frac{\Sigma_t}{\Sigma_0}+q^T\frac{\Sigma_T}{\Sigma_0},
 \qquad U=1-\Vbar=\sum_{t\le T}q^ta_t ,
\]
where the term $q^T$ is absent for $T=\infty$, and
Lemmas~\ref{he:lem:M} to~\ref{he:lem:abs} and
Theorem~\ref{he:thm:frontier} hold for every $T$.

\subsection{The belief-indexed recursion}
Let the two potential insiders use the same pure strategy
$x_t=\xi_t(v,y^{t-1})$. Write $\omega_0=(1-p)^2$, $\omega_1=2p(1-p)$,
$\omega_2=p^2$ and $\varphi_s$ for the $\mathcal N(0,s^2)$ density.

\begin{proposition}[exact filter]\label{dh2:prop:filter}
The measures
$\alpha^n_t(dv)=\Prob(n,\,v\in dv\mid y^t)$, $n=0,1,2$, satisfy
\begin{equation}\label{dh2:eq:filter}
 \alpha^n_t(dv)=\frac{\varphi_s\bigl(y_t-n\,\xi_t(v,y^{t-1})\bigr)\,\alpha^n_{t-1}(dv)}
 {\sum_m\int\varphi_s\bigl(y_t-m\,\xi_t(w,y^{t-1})\bigr)\alpha^m_{t-1}(dw)},
\qquad \alpha^n_0(dv)=\omega_n\,\mathcal N(0,\Sigma_0)(dv).
\end{equation}
Consequently $p_t=\sum_n\int v\,\alpha^n_t(dv)$, and the market maker's
belief in two insiders
$\gamma_t:=\Prob(n=2\mid y^t)=\alpha^2_t(\R)$ is a bounded martingale
with $\gamma_0=p^2$. An entrant who knows $v$ and its own orders holds
the belief $\chi_t=\Prob(\text{rival entered}\mid v,y^t)$, with
$\chi_0=p$ and
\begin{equation}\label{dh2:eq:chi}
 \chi_t=\frac{\chi_{t-1}\varphi_s(y_t-x_t-\xi_t)}
 {\chi_{t-1}\varphi_s(y_t-x_t-\xi_t)+(1-\chi_{t-1})\varphi_s(y_t-x_t)},
 \qquad \xi_t=\xi_t(v,y^{t-1}),
\end{equation}
where $x_t$ is the order it actually sent, on or off the equilibrium path.
When the rival mixes, $(\chi_t)$ is replaced by the joint posterior of
the rival's presence and of its drawn pure strategy.
\end{proposition}
\begin{proof}
Conditionally on $(n,v,y^{t-1})$ the flow $y_t$ has density
$\varphi_s(y_t-n\xi_t)$; apply Bayes' rule. The equation for $\chi_t$ is Bayes'
rule under the insider's information. Every flow history has positive density,
so no off-path beliefs are needed.
\end{proof}

Given a price rule $P_t(y^t)$, the insider's state at date $t$ is
$(v,y^{t-1},\chi_{t-1})$, together with the posterior over the rival's
pure strategy if the rival mixes. With orders restricted to $[-M,M]$
and $T<\infty$ its value function $\mathcal W_t$ satisfies, with
$\mathcal W_{T+1}=0$,
\begin{equation}\label{dh2:eq:bellman}
 \mathcal W_t(v,y^{t-1},\chi)=\max_{|x|\le M}\ \E_{\chi}\Bigl[x\bigl(v-P_t(y^t)\bigr)
 +q\,\mathcal W_{t+1}(v,y^t,\chi')\Bigr],
\end{equation}
where $y_t=x+\mathbf 1_{R}\,\xi_t+u_t$, $R$ is the event that the rival
is present, $\Prob(R)=\chi$, and $\chi'$ is given by
\eqref{dh2:eq:chi}; the entrant's value is $W=q\,\mathcal W_1$. The
posterior $\chi'$ depends on the insider's own order: after a
deviation the insider's belief about the flow differs from the market
maker's. An equilibrium in pure strategies is a pair $(\xi,P)$ such
that $P$ is the price generated by \eqref{dh2:eq:filter} and $\xi$
attains the maximum in \eqref{dh2:eq:bellman}. The existence proof
below does not use the recursion; it works with strategies in normal
form.

\subsection{Existence in a compact strategy class}
Fix $M>0$ and constants $\Lambda_t>0$. Let $\mathcal X$ be the set of
strategy sequences $\xi=(\xi_t)_{t\le T}$ with $\xi_t:\R^t\to[-M,M]$
$\Lambda_t$-Lipschitz in $(v,y^{t-1})$, with the topology of locally
uniform convergence at each date. Each coordinate set is closed and,
by the Arzel\`a--Ascoli theorem, compact and metrizable; by Tychonoff's
theorem for countable products $\mathcal X$ is compact and metrizable.
Let $\mathcal P(\mathcal X)$ be the set of Borel probability measures
on $\mathcal X$ with the weak topology; it is a compact convex
metrizable subset of the locally convex space of finite signed
measures on $\mathcal X$.

\begin{definition}[capped game]\label{dh2:def:capped}
In the \emph{capped game} with parameters $(M,(\Lambda_t),T)$ a pure
trading strategy is an element of $\mathcal X$ and a mixed strategy is
an element $\varsigma$ of $\mathcal P(\mathcal X)$, drawn privately
before trading. Given a symmetric profile $(\varsigma,p)$, prices are
$P_t=\E[v\mid y^t]$ under the law generated by $(\varsigma,p)$, and
$W(\xi;\varsigma,p)$ is the expected trading gain of an entrant who
uses $\xi\in\mathcal X$ against a rival who enters with probability $p$
and draws from $\varsigma$. The profile $\varsigma$ is a
\emph{symmetric trading equilibrium at $p$} if $\varsigma$ is carried
by $\arg\max_{\xi\in\mathcal X}W(\xi;\varsigma,p)$. Deviations are
restricted to $\mathcal X$ as well.
\end{definition}

\begin{theorem}[existence in the capped game, finite or infinite horizon]\label{dh2:thm:exist}
For all $D>0$, $\sigma,\Sigma_0>0$, $M>0$, $(\Lambda_t)$ and
$T\le\infty$:
\begin{enumerate}
\item for every $p\in[0,1]$ the capped game has a symmetric trading
equilibrium at $p$;
\item for every $k>0$ there are $p\in[0,1]$ and
$\varsigma\in\mathcal P(\mathcal X)$ such that $\varsigma$ is a
symmetric trading equilibrium at $p$ and, with
$W^*=\max_{\xi\in\mathcal X}W(\xi;\varsigma,p)$: $W^*=k$ if $0<p<1$,
$W^*\le k$ if $p=0$, $W^*\ge k$ if $p=1$.
\end{enumerate}
\end{theorem}
\begin{proof}
\emph{Reference measure.} Let $\Prob_0$ make
$v\sim\mathcal N(0,\Sigma_0)$ and $y_j$ independent
$\mathcal N(0,s^2)$ variables, independent of $v$, and put
$g(y,x)=\exp\bigl((yx-x^2/2)/s^2\bigr)$,
$\mathcal L_t(x)=\prod_{j\le t}g(y_j,x_j)$. With
$\varsigma^{\otimes n}$ the law of $n$ independent draws and
$\E_v$ the integral over $v$ alone,
\[
 P_t(y^t)=\frac{\sum_n\omega_n\int\E_v\bigl[v\,\mathcal L_t(\xi^1+\dots+\xi^n)\bigr]\varsigma^{\otimes n}(d\xi)}
 {\sum_n\omega_n\int\E_v\bigl[\mathcal L_t(\xi^1+\dots+\xi^n)\bigr]\varsigma^{\otimes n}(d\xi)},
\]
and the value of the pure strategy $\xi$ against $(\varsigma,p)$ is
\[
 W(\xi;\varsigma,p)=\sum_{t\le T}q^t\,\E_0\Bigl[\int\bigl\{(1-p)\mathcal L_t(\xi)+p\,\mathcal L_t(\xi+\xi')\bigr\}\varsigma(d\xi')\;
 \xi_t\,(v-P_t)\Bigr],
\]
all strategies being evaluated at $(v,y^{j-1})$.

\emph{Continuity of each term.} Since total orders are at most $2M$ in
absolute value, $\mathcal L_t$ lies between
$\prod_{j\le t}\allowbreak\exp\bigl(-(2M|y_j|+2M^2)/s^2\bigr)$ and
$\prod_{j\le t}\allowbreak\exp\bigl(2M|y_j|/s^2\bigr)$, so that
$|P_t(y^t)|\le\E|v|\allowbreak\prod_{j\le t}\exp\bigl((4M|y_j|+2M^2)/s^2\bigr)$.
For fixed $(v,y^t)$ the likelihood is continuous in the strategies,
and by dominated convergence so are the integrals over $v$, jointly in
the strategies and $y^t$. A jointly continuous function on the product
of a compact metric space and $\R^t$ is continuous in the second
argument uniformly over the first on compact sets, and
$\varsigma_m\to\varsigma$ weakly implies
$\varsigma_m^{\otimes n}\to\varsigma^{\otimes n}$. Hence $P_t$ is
continuous in $(\varsigma,p,y^t)$, the denominator being positive. The
integrand of each term of $W$ then converges pointwise along any
convergent sequence $(\xi_m,\varsigma_m,p_m)$ and is dominated by a
$\Prob_0$-integrable function of $(v,y^t)$, so each term of $W$ is
continuous in $(\xi,\varsigma,p)$.

\emph{Uniform tail for $T=\infty$.} Fix $(\varsigma,p)$ and let
$\Prob^\circ$ be the law generated by $(\varsigma,p)$ conditional on
the focal player having entered if $p\ge\frac12$, and on its not having
entered if $p<\frac12$. Since $P_t=\E[v\mid y^t]$ under the
unconditional law and the conditioning event has probability at least
$\frac12$, $\E^\circ|P_t|^r\le2\,\E|v|^r$ for all $r\ge1$. The law of
the flows when the focal player enters and uses $\xi\in\mathcal X$
arises from $\Prob^\circ$ by a shift of the noise that is predictable
and bounded by $2M$. Hence its density $\mathcal L^{\mathrm{dev}}_t$ on
the first $t$ auctions has
$\E^\circ(\mathcal L^{\mathrm{dev}}_t)^{r'}\le\exp\bigl(r'(r'-1)\,2M^2t/s^2\bigr)$.
With $1/r+1/r'=1$, H\"older's inequality gives
\[
 \E^{\mathrm{dev}}|P_t|\le(2\,\E|v|^r)^{1/r}\exp\bigl((r'-1)\,2M^2t/s^2\bigr).
\]
Choose $r'>1$ with $2(r'-1)M^2/s^2\le D/2$. Then
$q^t\,\E^{\mathrm{dev}}|\xi_t(v-P_t)|\le Mq^t\bigl(\E|v|+C_re^{Dt/2}\bigr)$
with $C_r=(2\,\E|v|^r)^{1/r}$, which is summable uniformly in
$(\xi,\varsigma,p)$. So $W$ is a uniform limit of continuous partial
sums and is jointly continuous on
$\mathcal X\times\mathcal P(\mathcal X)\times[0,1]$.

\emph{Fixed point.} By Berge's maximum theorem
$W^*(\varsigma,p)=\max_{\mathcal X}W(\cdot;\varsigma,p)$ is continuous
and $B(\varsigma,p):=\arg\max_{\mathcal X}W(\cdot;\varsigma,p)$ is
nonempty, compact and upper hemicontinuous. On the compact convex set
$\mathcal P(\mathcal X)\times[0,1]$ define the correspondence that
sends $(\varsigma,p)$ to the set of pairs $(\varsigma',p')$ with
$\varsigma'(B(\varsigma,p))=1$ and
$p'\in\arg\max_{p''\in[0,1]}p''\,(W^*(\varsigma,p)-k)$. Its values are
nonempty and convex: the measures carried by a fixed closed set form a
convex set, and the second set is $\{0\}$, $\{1\}$ or $[0,1]$. Its
graph is closed. Indeed, let
$(\varsigma_m,p_m,\varsigma'_m,p'_m)\to(\varsigma,p,\varsigma',p')$ in
the graph. For every open $G\supset B(\varsigma,p)$, upper
hemicontinuity gives $B(\varsigma_m,p_m)\subset G$ for large $m$, so
$\varsigma'(\bar G)\ge\limsup\varsigma'_m(\bar G)=1$; intersecting
over a decreasing sequence of such $G$ with
$\bigcap\bar G=B(\varsigma,p)$ gives $\varsigma'(B(\varsigma,p))=1$.
The condition on $p'$ is closed by the continuity of $W^*$. The
Kakutani--Fan--Glicksberg fixed-point theorem gives a fixed point
$(\varsigma,p)$. By construction $\varsigma$ is a symmetric trading
equilibrium at $p$ with consistent prices, and $p$ maximizes
$p''(W^*-k)$, which is the statement on $W^*$. For part 1 fix $p$ and
use the first coordinate only.
\end{proof}

\begin{remark}[what the theorem covers]\label{dh2:rem:regulated}
(a) The entry probability is part of the fixed point: the theorem
imposes entry-stage optimality and post-entry optimality jointly, and
needs no continuity of an equilibrium selection in $p$, in contrast
with Proposition~\ref{he:prop:exist}. (b) The theorem concerns a
regulated game: orders and their sensitivity to the state are capped,
and deviations are capped in the same way. It gives no bound that is
uniform as $M,\Lambda_t\to\infty$ and therefore no equilibrium in
unrestricted strategies. For one potential insider and one auction
such a bound is available and the cap is removed in
Section~\ref{hu:sec:one}. (c) The case $p=0$ can occur. At $p=0$ prices
vanish and
$W^*=W_0:=\max_{\xi\in\mathcal X}\sum_{t\le T}q^t\E[\xi_tv]\le M\,\E|v|\,q/(1-q)$.
Hence $p=0$ satisfies part 2 if and only if $k\ge W_0$, and every
equilibrium of part 2 has $p>0$ when $k<W_0$.
Theorem~\ref{he:thm:nopure}(1) excludes $p=0$ only because orders are
unbounded there. (d) The proof
uses $N=2$ only through the weights $\omega_n$ and the bound $2M$ on
the total order. For a pool of $N$ players with binomial weights and
total orders bounded by $NM$ the same argument applies without change;
the focal player's shift of the noise is still bounded by $2M$.
(e) Every equilibrium of part 2 with $p>0$ is an entry-rational profile
in the sense of Definition~\ref{he:def:eq}, since $W^*\ge k$. The lower
bound on entry of Theorem~\ref{he:thm:entry}(2) does not apply, because
its test orders are unbounded.
\end{remark}

\begin{proposition}[the outcome is not weakly continuous in randomized strategies]\label{dh2:prop:osc}
Let $T=1$, $0<p<1$, $s=\Sigma_0=1$, and identify a randomized strategy
with the joint law of $(v,x)$ whose first marginal is
$\mathcal N(0,1)$. Let both insiders use the pure strategy
$\xi_m(v)=\mathrm{sign}(\sin mv)$. As $m\to\infty$ these strategies
converge weakly to the strategy $\varsigma_\infty$ that sends $\pm1$
with probability $\frac12$ each, independently of $v$. The flow
densities $f_m$ and the beliefs $\gamma_1$ under $(\xi_m,\xi_m)$ do not
converge to those under $(\varsigma_\infty,\varsigma_\infty)$ with
independent private randomization.
\end{proposition}
\begin{proof}
For bounded continuous $f$ and any function $g$ on $\{-1,1\}$,
$\E[f(v)g(\xi_m(v))]\to\E f(v)\cdot\tfrac12(g(1)+g(-1))$ by the
Riemann--Lebesgue lemma, which is the weak convergence. Both entrants
see the same $v$, so their orders are equal along the sequence, and
with $\varphi=\varphi_1$
\[
 f_m(y)\to(1-p)^2\varphi(y)+2p(1-p)\,\tfrac{\varphi(y-1)+\varphi(y+1)}2
 +p^2\,\tfrac{\varphi(y-2)+\varphi(y+2)}2 ,
\]
the density generated by a common coin. With independent coins the
last term is
$p^2\bigl[\tfrac14\varphi(y-2)+\tfrac12\varphi(y)+\tfrac14\varphi(y+2)\bigr]$.
The difference
$\tfrac{p^2}4\bigl[\varphi(y-2)+\varphi(y+2)-2\varphi(y)\bigr]$ is
negative at $y=0$. The belief is $\gamma_1(y)=p^2\ell_2(y)/f(y)$ with
$\ell_2$ the two-insider term divided by $p^2$ and
$f=(1-p)^2\varphi+2p(1-p)\tfrac{\varphi(\cdot-1)+\varphi(\cdot+1)}2+p^2\ell_2$.
The map $\ell\mapsto p^2\ell/(c+p^2\ell)$ is strictly increasing for
$c>0$, and at $y=0$ the independent-coin value
$\ell_2=\tfrac12(\varphi(2)+\varphi(0))$ exceeds the common-coin value
$\varphi(2)$, so the beliefs have different limits at $y=0$.
\end{proof}

\begin{remark}[what the example does and does not show]\label{dh2:rem:osc}
Proposition~\ref{dh2:prop:osc} is a statement about one topology. The
natural route to existence without caps is to randomize strategies
conditionally on the private information and to use weak convergence
of the joint laws, which makes the strategy space compact without a
Lipschitz bound. The example shows that the flow law, and with it the
market maker's belief and each player's payoff, is not continuous in
that topology, because the two insiders share the continuously
distributed observation $(v,y^{t-1})$: correlated oscillations of both
orders converge weakly to independent randomizations but generate the
flow law of a common randomization. The hypotheses of the fixed-point
theorem used in Theorem~\ref{dh2:thm:exist} are therefore not available
on that space. This shows that one method of proof fails. It is not a
non-existence result, and it does not show that the best-response
correspondence has no fixed point. In the example the price itself has
the same limit under both randomizations. With a base order that
depends on the value, $x=\tfrac12\mathrm{sign}(v)+\tfrac12\mathrm{sign}(\sin mv)$
and $p=\tfrac12$, a numerical check finds that the price function is
at sup-distance $0.045$ ($m=20$) and $0.012$ ($m=80$) from the
common-coin limit on $|y|\le4$ and stays at distance $0.046$ from the
independent-coin price; this is a numerical observation.
\end{remark}

\subsection{The floor in the capped game and with finitely many auctions}

\begin{corollary}[positive floor for two potential insiders]\label{dh2:thm:floor}
Every symmetric entry-rational profile of two potential insiders with
entry probability $p\in[0,1]$, in any strategy class, for any
$T\le\infty$ and any $\Delta>0$, has
\[
 \Vbar\ \ge\ \max\bigl\{V_{\min}(z),\ (1-p)^2\bigr\},
\]
with $V_{\min}(z)>0$ as in Theorem~\ref{he:thm:floor}. This holds in
particular for every equilibrium of Theorem~\ref{dh2:thm:exist}(2)
and for every hidden-entry equilibrium in unrestricted strategies.
Hence, for every $k>0$ and along any sequence of such profiles,
$\liminf_{\Delta\downarrow0}\Vbar\ge V_{\min}(k/\Gmax)>0$.
\end{corollary}
\begin{proof}
For $p>0$ this is Theorem~\ref{he:thm:floor}(1) and
Lemma~\ref{he:lem:abs}, which hold for every $T$ and every strategy
class by the paragraph on a finite number of auctions in
Section~\ref{mod:he}. If $p=0$ then $U=0$ by Lemma~\ref{he:lem:abs}.
\end{proof}

The floor is not claimed to be sharp. The frontier is what makes it
informative at and below the profit ceiling: the elementary bounds
$\Phi\le1$ and $\Phi^2\le2U$ give $U\le\min\{1/z,2/z^2\}$, which is
vacuous for $z\le1$.

\begin{proposition}[a fixed number of auctions]\label{dh2:prop:fixedT}
If $T<\infty$, every entry-rational profile has
$\Vbar\ge1-\sqrt{2\nu\Delta T}/z$. Hence $\Vbar\to1$ as
$\Delta\downarrow0$ with $T$ fixed.
\end{proposition}
\begin{proof}
If $\E[n]>0$, then by Lemma~\ref{he:lem:abs}, entry rationality,
Lemma~\ref{he:lem:M} and the Cauchy--Schwarz inequality
$U\le\E[n]\le\Pi/k\le s\sqrt{\Sigma_0}\sum_{t\le T}q^t\sqrt{a_t}/k
\le\Gmax\sqrt{2D\,T}/k$. If $\E[n]=0$, $U=0$.
\end{proof}

The fast-trading question with finitely many auctions is thus
meaningful only if their number grows, for instance $T\Delta=H$ with a
fixed horizon $H$. Corollary~\ref{dh2:thm:floor} covers that case
uniformly in $H$. A sharper bound at given $(D,T)$ replaces
$\Gmax\Phi(U)$ by
\[
 \Psi_{D,T}(U)\,\Gmax,\qquad
 \Psi_{D,T}(U)=\sqrt{2D}\max\Bigl\{\sum_{t\le T}q^t\sqrt{a_t}:\ a_t\ge0,\ \sum a_t\le1,\ \sum q^ta_t=U\Bigr\},
\]
which is the bound of Lemmas~\ref{he:lem:M} and~\ref{he:lem:U} before
the relaxation to $\Phi$.

\subsection{Numerical illustration, \texorpdfstring{$T=2,3,4$}{T = 2, 3, 4}}
The numbers below come from a numerical check in the companion
repository with $\Sigma_0=\sigma=\nu=1$ and orders
\[
 x_t=s\,(v-p_{t-1})\bigl[\vartheta_{0,t}+\vartheta_{1,t}(\chi_{t-1}-p)+\vartheta_{2,t}(v-p_{t-1})^2\bigr].
\]
The market maker's belief follows \eqref{dh2:eq:filter} with quadrature in $v$;
flows are simulated. The coefficients solve the first-order conditions of a
deviating entrant within this family. These orders are not bounded or
Lipschitz, so they are not elements of $\mathcal X$, and the computed points are
numerical stationary profiles, not certified equilibria and not
instances of Theorem~\ref{dh2:thm:exist}. To test them a
deviator is then optimized over a family with three further terms and evaluated
on an independent sample. At $p=1$ the computation returns the known-count
finite-horizon duopoly coefficients. Each row of Table~\ref{dh2:tab:num}
is read as an entry-rational profile for the cost $k=W$, $z=W/\Gmax$.

\begin{table}[ht]\centering\small
\begin{tabular}{rrrrrrrrr}
\toprule
$D$&$T$&$p$&$z=W/\Gmax$&$\Vbar$&floor from $\Psi_{D,T}$&$V_{\min}(z)$&$(1-p)^2$&gain$/W$\\
\midrule
0.25&2&0.3&0.473&0.784&0.221&0.020&0.490&0.0003\\
0.25&2&0.6&0.312&0.573&0.221&0.007&0.160&0.0003\\
0.25&2&0.9&0.224&0.414&0.221&0.003&0.010&0.0001\\
0.25&2&1&0.203&0.375&0.221&0.003&0.000&0.0000\\
0.25&3&0.3&0.576&0.771&0.221&0.033&0.490&0.0013\\
0.25&3&0.6&0.381&0.554&0.221&0.012&0.160&0.0001\\
0.25&3&0.9&0.268&0.387&0.221&0.005&0.010&0.0000\\
0.25&3&1&0.239&0.348&0.221&0.004&0.000&0.0000\\
0.25&4&0.3&0.650&0.775&0.221&0.044&0.490&0.0015\\
0.25&4&0.6&0.431&0.554&0.221&0.016&0.160&0.0001\\
0.25&4&0.9&0.300&0.382&0.221&0.007&0.010&0.0000\\
0.25&4&1&0.263&0.343&0.221&0.005&0.000&0.0000\\
0.0625&2&0.3&0.308&0.724&0.061&0.007&0.490&0.0003\\
0.0625&2&0.6&0.204&0.457&0.061&0.003&0.160&0.0004\\
0.0625&2&0.9&0.146&0.258&0.061&0.001&0.010&0.0001\\
0.0625&2&1&0.132&0.211&0.061&0.001&0.000&0.0000\\
0.0625&3&0.3&0.403&0.695&0.062&0.013&0.490&0.0011\\
0.0625&3&0.6&0.267&0.411&0.061&0.005&0.160&0.0002\\
0.0625&3&0.9&0.187&0.199&0.061&0.002&0.010&0.0000\\
0.0625&3&1&0.166&0.153&0.061&0.002&0.000&0.0000\\
0.0625&4&0.3&0.485&0.689&0.067&0.021&0.490&0.0020\\
0.0625&4&0.6&0.322&0.395&0.061&0.008&0.160&0.0001\\
0.0625&4&0.9&0.223&0.177&0.061&0.003&0.010&0.0000\\
0.0625&4&1&0.194&0.134&0.061&0.002&0.000&0.0000\\
\bottomrule
\end{tabular}
\caption{Numerical stationary profiles of two potential insiders with
$T$ auctions. The last column is the largest gain found for a deviating
entrant, relative to $W$, with negative estimates set to
zero.}\label{dh2:tab:num}
\end{table}

Every row satisfies the floor of Corollary~\ref{dh2:thm:floor}, the
horizon-specific floor from $\Psi_{D,T}$ and the absence floor. The computed
errors are far above $V_{\min}$, so the floor is loose in these examples
and the examples do not test its sharpness. The
horizon-specific column is essentially the trivial bound $1-q$ from the period
before the first auction, which vanishes with $\Delta$. The largest deviation
gain found is $0.2$ per cent of $W$; this is a lower bound on the true gain.
At $p=1$, starting the solver at $0.7$ times the known-count coefficients
returns those coefficients up to Monte Carlo error (largest gap $0.05$, on the
last date of $T=4$).

\section{One potential insider and one auction: existence without a cap}\label{hu:sec:one}

Theorem~\ref{dh2:thm:exist} caps the orders and their Lipschitz
constants, and it gives no bound that is uniform in the caps
(Remark~\ref{dh2:rem:regulated}(b)). This section removes the cap in
the smallest case, one potential insider and one auction ($N=1$,
$T=1$). Entry is still hidden: the market maker does not know whether
the potential insider has entered and prices the flow with a mixture.
With one potential insider the expected payoff of a trading plan is
affine in the value. This gives a nondecreasing best response and a
bound on the order of each type that involves no cap
(Theorem~\ref{hu:thm:env}). With these two facts a trading equilibrium
in unrestricted order functions exists for every entry probability, as
a limit of capped equilibria (Theorem~\ref{hu:thm:one}), and the entry
probabilities of capped equilibria at a fixed cost stay away from zero
as the cap is removed (Proposition~\ref{hu:prop:pmin}). Four things
are not proved: an equilibrium at a prescribed cost, square
integrability of the limit orders, the case of several auctions, and
the case of two or more potential insiders.
Section~\ref{hu:sec:missing} states what is missing in each case. The
dynamic game with two potential insiders of Section~\ref{mod:dh2}
remains capped.

\subsection{An order bound for one potential insider}

Let $N=1$ and $T\le\infty$, and let $P_t(y_1,\dots,y_t)$, $t\le T$, be
arbitrary measurable price functions; they need not be Bayesian. An
entrant knows $v$ and its own orders, hence the noise
$u_1,\dots,u_{t-1}$. A \emph{plan} $\eta$ prescribes orders
$x_t=\eta_t(u_1,\dots,u_{t-1},\omega)$, where $\omega$ is a private
randomization independent of $(v,u)$, with $|x_t|\le M$ for a cap
$M\in(0,\infty]$. Every strategy of an entrant of a given type $v$ is
a plan, and every plan can be used by every type. There is no rival,
so the law of the flows $y_t=\eta_t+u_t$ under a plan does not depend
on $v$. For plans with
\[
 \E\sum_{t\le T}q^t|\eta_t|<\infty,\qquad \E\sum_{t\le T}q^t|\eta_tP_t|<\infty
\]
put
\[
 X(\eta):=\E\sum_{t\le T}q^t\eta_t,\qquad
 C(\eta):=\E\sum_{t\le T}q^t\eta_tP_t,\qquad
 w(v):=\sup_\eta\bigl\{v\,X(\eta)-C(\eta)\bigr\},
\]
the supremum being over these plans. The number $w(v)$ is the largest
expected trading gain of an entrant of type $v$.

\begin{theorem}[monotone position and order bound]\label{hu:thm:env}
Let $N=1$, and suppose that $\E\,w(v)<\infty$ under
$v\sim\mathcal N(0,\Sigma_0)$. Then $w$ is convex, finite and
nonnegative. If a plan $\eta^{v_0}$ attains $w(v_0)$, the discounted
expected position $X^*(v_0):=X(\eta^{v_0})$ is a subgradient of $w$ at
$v_0$, and
\begin{equation}\label{hu:eq:env}
 |X^*(v_0)|\ \le\ \frac{\E\,w(v)}{\E\,(v-|v_0|)_+}.
\end{equation}
On the set of values at which the supremum is attained, $X^*$ is
nondecreasing.
\end{theorem}
\begin{proof}
$w$ is a supremum of affine functions of $v$, and the zero plan gives
$w\ge0$. A convex function with finite mean under a Gaussian law is
finite. By the definition of $w$,
\[
 w(v)\ \ge\ v\,X(\eta^{v_0})-C(\eta^{v_0})=w(v_0)+X^*(v_0)\,(v-v_0)
\]
for all $v$, which is the subgradient property; subgradients of a
convex function are nondecreasing. Let $v_0\ge0$. If
$X^*(v_0)\ge0$, the last display and $w\ge0$ give
$w(v)\ge X^*(v_0)(v-v_0)_+$, and taking expectations gives
\eqref{hu:eq:env}. If $X^*(v_0)<0$, then
$w(v)\ge|X^*(v_0)|\,(v_0-v)_+$, and
$\E(v_0-v)_+=\E(v-v_0)_++v_0\ge\E(v-v_0)_+$. The case $v_0<0$ follows
by the symmetry of the prior.
\end{proof}

The bound contains neither the cap $M$ nor a Lipschitz constant. The
expected trading gain of an entrant is $W=\E\,w(v)$. In an equilibrium
with entry probability $p\in(0,1)$ one has $W=k$, so that
\eqref{hu:eq:env} is uniform in all caps at a given cost. As
$|v_0|\to\infty$ the right-hand side of \eqref{hu:eq:env} grows like
$\E\,w(v)\,\sqrt{2\pi}\,\Sigma_0^{-3/2}\,v_0^2\,e^{v_0^2/(2\Sigma_0)}$.

\subsection{One auction}\label{hu:sec:oneauction}

Let $T=1$, and write $\varphi_s$ for the $\mathcal N(0,s^2)$ density.
For a measurable, locally bounded order function $\xi:\R\to\R$ (every
nondecreasing function is one) and an entry probability
$p\in[0,1]$ put
\begin{align*}
 f(y)&:=(1-p)\,\varphi_s(y)+p\,\E\,\varphi_s\bigl(y-\xi(v)\bigr),\\
 P(y)&:=\frac{p\,\E\bigl[v\,\varphi_s\bigl(y-\xi(v)\bigr)\bigr]}{f(y)},\qquad
 Q(x):=\int P(y)\,\varphi_s(y-x)\,dy .
\end{align*}
Here $f$ is the density of the flow $y_1$ when the entrant submits
$\xi(v)$, $P(y_1)=\E[v\mathbf 1_{n=1}\mid y_1]$ is the Bayesian price
$p_1$, and $Q(x)$ is the expected price paid on an order $x$. An
entrant of type $v$ who submits $x$ earns $q\,x\,(v-Q(x))$. Write
\[
 w(v):=\sup_{x\in\R}x\,\bigl(v-Q(x)\bigr),\qquad W:=q\,\E\,w(v).
\]
Randomizing over orders cannot raise the payoff of a type, so this
$w$ is $1/q$ times the function $w$ of Theorem~\ref{hu:thm:env} with
$T=1$ and $M=\infty$.

\begin{lemma}[price estimates]\label{hu:lem:Q}
Let $\xi$ be measurable and locally bounded, and $p\in[0,1]$.
\begin{enumerate}
\item For every $r\ge1$, $\int|P(y)|^rf(y)\,dy\le p\,\E|v|^r$.
\item Let $|\xi(v)|\le B_1$ for $|v|\le\sqrt{\Sigma_0}$, and
 $c_0:=\Prob(|v|\le\sqrt{\Sigma_0})$. Then
 $f(y)\ge c_0\,\varphi_s(|y|+B_1)$ for all $y$, and for all $a\ge1$,
 $x\in\R$ and $R>0$,
 \[
  \int|P(y)|^a\varphi_s(y-x)\,dy\le\bigl(p\,\E|v|^{2a}\bigr)^{1/2}C(x,B_1),
  \qquad
  \int_{-R}^{R}P(y)^2\,dy\le\frac{p\,\Sigma_0}{c_0\,\varphi_s(R+B_1)},
 \]
 where
 $C(x,B_1):=\bigl(\int\varphi_s(y-x)^2/(c_0\varphi_s(|y|+B_1))\,dy\bigr)^{1/2}$
 is finite and locally bounded in $x$. In particular $Q$ is finite
 and continuous.
\item Let $\xi_j\to\xi$ almost everywhere and $p_j\to p$, and let
 $|\xi_j(v)|\le B_1$ for $|v|\le\sqrt{\Sigma_0}$ and all $j$. Then
 $P_j\to P$ pointwise and $Q_j\to Q$ uniformly on compact sets.
\end{enumerate}
\end{lemma}
\begin{proof}
(1) $P(y)=\E[v\mathbf 1_{n=1}\mid y_1=y]$, so the conditional Jensen
inequality gives
$|P(y_1)|^r\le\E[|v|^r\mathbf 1_{n=1}\mid y_1]$; take expectations.
(2) On $\{|v|\le\sqrt{\Sigma_0}\}$,
$\varphi_s(y-\xi(v))\ge\varphi_s(|y|+B_1)$, and
$\varphi_s(y)\ge\varphi_s(|y|+B_1)$, so
$f(y)\ge(1-p+p\,c_0)\,\varphi_s(|y|+B_1)$. The first inequality is the
Cauchy--Schwarz inequality for the factors $|P|^a\sqrt f$ and
$\varphi_s(y-x)/\sqrt f$, with part~(1) for $r=2a$. The exponent of
the integrand in $C(x,B_1)^2$ is $-y^2/(2s^2)$ plus terms that are
linear in $|y|$, with coefficients continuous in $x$. The second
inequality is part~(1) with $r=2$ and the lower bound on $f$ on
$[-R,R]$. (3) The denominator converges by bounded convergence and the
numerator by dominated convergence, with the dominating function
$|v|\,\varphi_s(0)$; the limit of the denominator is positive. For
$|x|\le R$,
\[
 \varphi_s(y-x)\le\psi_R(y):=\varphi_s(y-R)+\varphi_s(y+R)+\varphi_s(0)\,\mathbf 1_{|y|\le R}.
\]
By part~(2) with $a=2$ and $x=\pm R$, the integrals
$\int P_j^2\,\psi_R\,dy$ are bounded in $j$. The functions $P_j$ are
therefore uniformly integrable with respect to the finite measure
$\psi_R(y)\,dy$, and Vitali's theorem gives
$\sup_{|x|\le R}|Q_j(x)-Q(x)|\le\int|P_j-P|\,\psi_R\,dy\to0$. Continuity
of $Q$ follows by dominated convergence with the dominating function
$|P|\,\psi_R$.
\end{proof}

\begin{theorem}[existence in unrestricted order functions]\label{hu:thm:one}
Let $N=1$, $T=1$ and $p\in(0,1]$. There is a nondecreasing function
$\xi:\R\to\R$ such that, with $P$ and $Q$ generated by $(p,\xi)$, the
order $\xi(v)$ maximizes $x\,(v-Q(x))$ over all real $x$, for every
$v$. Moreover:
\begin{enumerate}
\item $|\xi(v)|\le b_p(v):=s\sqrt{\Sigma_0/p}\,\big/\,\E\,(v'-|v|)_+$
 for every $v$, where $v'\sim\mathcal N(0,\Sigma_0)$;
\item along a sequence of caps $M\to\infty$, $\xi$ is the pointwise
 limit of order functions $\xi_M$ such that $(p,\xi_M)$ is a trading
 equilibrium of the game with orders and deviations restricted to
 $[-M,M]$;
\item $0<W\le q\,s\sqrt{\Sigma_0/p}$.
\end{enumerate}
Consequently, at the cost $k=W$ if $p<1$, and at every cost $k\le W$
if $p=1$, neither the entry decision nor the order of any type can be
improved: $(p,\xi)$ with Bayesian prices satisfies the optimality
conditions of Definition~\ref{he:def:eq} for $N=1$ and $T=1$, against
all real orders.
\end{theorem}

Definition~\ref{he:def:eq} also asks that the profile be admissible,
which for $T=1$ means $\E\,\xi(v)^2<\infty$. The theorem does not
prove this (Section~\ref{hu:sec:missing}). For $p=1$ the linear order
$\xi(v)=(s/\sqrt{\Sigma_0})\,v$ of the one-auction model of
\citet{kyle1985} is nondecreasing and optimal against all real orders,
with $W=q\,s\sqrt{\Sigma_0}/2$; whether it is the function obtained in
the theorem is not examined.

\begin{proof}
\emph{Capped game.} Fix $M<\infty$ and let $\mathcal K_M$ be the set of
nondecreasing functions $\R\to[-M,M]$, regarded as a subset of
$L^1(\mathcal N(0,\Sigma_0))$. It is convex and closed, and by Helly's
selection theorem and bounded convergence it is compact. For
$\xi\in\mathcal K_M$ let
\[
 w^M_\xi(v):=\max_{|x|\le M}x\,\bigl(v-Q_\xi(x)\bigr),
\]
where $Q_\xi$ is generated by $(p,\xi)$ and depends only on the class
of $\xi$. The function $w^M_\xi$ is convex, as a maximum of affine
functions of $v$. Since $Q_\xi$ is continuous, the maximum is attained,
and the subdifferential of $w^M_\xi$ at $v$ is the convex hull of the
set of maximizers. Hence the right derivative
$\mathcal T\xi:=(w^M_\xi)'_+$ is the largest maximizer at every $v$;
it is nondecreasing with values in $[-M,M]$, so
$\mathcal T:\mathcal K_M\to\mathcal K_M$. This map is continuous. It
suffices to consider $\xi_j\to\xi$ almost everywhere in $\mathcal K_M$.
By Lemma~\ref{hu:lem:Q}(3) with $B_1=M$, $Q_{\xi_j}\to Q_\xi$ uniformly
on $[-M,M]$, so $w^M_{\xi_j}\to w^M_\xi$ pointwise. Pointwise
convergence of convex functions implies convergence of their one-sided
derivatives at every point at which the limit is differentiable, that
is outside a countable set, and bounded convergence gives
$\mathcal T\xi_j\to\mathcal T\xi$ in $L^1$. Schauder's fixed-point
theorem gives $\xi_M\in\mathcal K_M$ with $\mathcal T\xi_M=\xi_M$
almost everywhere. Replace $\xi_M$ by $\mathcal T\xi_M$; the prices do
not change, and now $\xi_M(v)$ maximizes $x(v-Q_M(x))$ over
$|x|\le M$ for every $v$, with $Q_M:=Q_{\xi_M}$. Write
$w_M:=w^M_{\xi_M}$.

\emph{Bounds that do not depend on the cap.} The profile $(p,\xi_M)$
is admissible, and the total informed order is
$\mathbf 1_{n=1}\xi_M(v)$. By Lemma~\ref{he:lem:M} and
Lemma~\ref{hu:lem:Q}(1) with $r=2$,
\[
 p\,\E\,w_M(v)=\E\bigl[\mathbf 1_{n=1}\,\xi_M(v)\,(v-p_1)\bigr]=\E[u_1p_1]
 \le s\sqrt{\E\,p_1^2}\le s\sqrt{p\,\Sigma_0}.
\]
Thus $\E\,w_M\le s\sqrt{\Sigma_0/p}$ for every $M$.
Theorem~\ref{hu:thm:env}, applied with $T=1$ and the cap $M$ to the
function $q\,w_M$ and the position $q\,\xi_M(v_0)$, gives
$|\xi_M(v)|\le b_p(v)$ for every $v$ and every $M$.

\emph{Removal of the cap.} The functions $\xi_M$ are nondecreasing and
bounded by the locally bounded function $b_p$. By Helly's selection
theorem and a diagonal argument, a sequence $M\to\infty$ exists along
which $\xi_M$ converges at every point to a nondecreasing function
$\xi$ with $|\xi|\le b_p$. Since $b_p$ is even and nondecreasing in
$|v|$, Lemma~\ref{hu:lem:Q}(3) applies with
$B_1=b_p(\sqrt{\Sigma_0})$ and gives $Q_M\to Q$ uniformly on compact
sets, where $Q$ is generated by $(p,\xi)$. Fix $v$. For every real
$x$ and all $M\ge|x|$, $w_M(v)\ge x\,(v-Q_M(x))$, so
$\liminf_Mw_M(v)\ge x\,(v-Q(x))$. On the other hand
\[
 w_M(v)=\xi_M(v)\bigl(v-Q_M(\xi_M(v))\bigr)\ \longrightarrow\ \xi(v)\bigl(v-Q(\xi(v))\bigr),
\]
because $\xi_M(v)\to\xi(v)$, $Q$ is continuous and the convergence of
$Q_M$ is locally uniform. Hence $\xi(v)$ attains
$\sup_xx(v-Q(x))=w(v)$, and $w_M\to w$ pointwise. Fatou's lemma gives
$\E\,w\le\liminf\E\,w_M\le s\sqrt{\Sigma_0/p}$. Since $Q$ is continuous,
$w(v)>0$ for every $v\ne Q(0)$, so $W>0$. This proves the first
statement and (1) to (3).

\emph{Entry.} A potential insider who enters earns $W$ before the
cost. For $p<1$ the cost $k=W$ makes entry indifferent, and for $p=1$
entry is optimal when $k\le W$.
\end{proof}

\begin{proposition}[capped entry equilibria keep the insider]\label{hu:prop:pmin}
Let $N=1$, $T=1$ and $k>0$.
\begin{enumerate}
\item For every $M>k/(q\,\E|v|)$ the game with orders and deviations
 restricted to $[-M,M]$ has an equilibrium $(p_M,\xi_M)$ with
 endogenous entry: $\xi_M\in\mathcal K_M$ is a best response at every
 $v$, $p_M\in(0,1]$, and the entrant's gain $W_M$ satisfies $W_M=k$ if
 $p_M<1$ and $W_M\ge k$ if $p_M=1$.
\item For every such family, $\liminf_{M\to\infty}p_M>0$.
\item Along a sequence $M\to\infty$, $p_M\to p^*\in(0,1]$ and
 $\xi_M\to\xi$ pointwise, where $\xi$ is nondecreasing and $\xi(v)$
 maximizes $x(v-Q(x))$ over all real $x$ for every $v$, with $Q$
 generated by $(p^*,\xi)$; and
 $W(p^*,\xi)\le\liminf_MW_M$. In particular $W(p^*,\xi)\le k$ if
 $p^*<1$.
\end{enumerate}
\end{proposition}
\begin{proof}
(1) For $(\xi,p)\in\mathcal K_M\times[0,1]$ let $w^M_{\xi,p}$ and
$\mathcal T_p\xi$ be defined as in the proof of
Theorem~\ref{hu:thm:one}, and apply the Kakutani--Fan--Glicksberg
theorem to the correspondence
\[
 (\xi,p)\ \longmapsto\ \{\mathcal T_p\xi\}\times
 \arg\max_{p'\in[0,1]}p'\bigl(q\,\E\,w^M_{\xi,p}(v)-k\bigr).
\]
By Lemma~\ref{hu:lem:Q}(3) with $B_1=M$, $Q_{\xi,p}$ is continuous in
$(\xi,p)$, uniformly on $[-M,M]$; hence $\mathcal T_p\xi$ and, by
dominated convergence, $\E\,w^M_{\xi,p}$ are continuous, and the
correspondence has a closed graph and convex values. At a fixed point,
$p=0$ would require $q\,\E\,w^M\le k$; but at $p=0$ prices vanish and
$q\,\E\,w^M=q\,M\,\E|v|>k$. Hence $p_M>0$, and the conditions on $W_M$
are the conditions for $p_M$ to maximize $p'(W_M-k)$. As in the proof
of Theorem~\ref{hu:thm:one}, $\xi_M$ can be taken to be a maximizer at
every $v$.
(2) If $p_M<1$ then $W_M=k$, and if $p_M=1$ then
$W_M\le q\,s\sqrt{\Sigma_0}$ by the flow identity. Thus
$W_M\le\bar W:=\max\{k,\,q\,s\sqrt{\Sigma_0}\}$, and
Theorem~\ref{hu:thm:env} gives
$|\xi_M(v)|\le\bar W/\bigl(q\,\E(v'-|v|)_+\bigr)$, uniformly in $M$.
Suppose $p_M\to0$ along a sequence. Lemma~\ref{hu:lem:Q}(2) with $a=1$
and $B_1=\bar W/(q\,\E(v'-\sqrt{\Sigma_0})_+)$ gives
$|Q_M(x)|\le(p_M\Sigma_0)^{1/2}C(x,B_1)\to0$ for every $x$. For
$M\ge|x|$, $w_M(v)\ge x\,(v-Q_M(x))$, so $\liminf w_M(v)\ge xv$ for
every real $x$, that is $w_M(v)\to\infty$ for $v\ne0$. By Fatou's
lemma $\E\,w_M\to\infty$, which contradicts
$q\,\E\,w_M=W_M\le\bar W$.
(3) Pass to a sequence with $p_M\to p^*$, which is positive by (2),
and repeat the third step of the proof of Theorem~\ref{hu:thm:one};
Lemma~\ref{hu:lem:Q}(3) allows $p_M$ to vary. Fatou's lemma gives the
inequality, and $p^*<1$ implies $p_M<1$ and $W_M=k$ for large $M$.
\end{proof}

\paragraph{Numerical illustration.}
For $\Sigma_0=s=1$ and with the factor $q$ omitted, a damped
best-response iteration on a grid (a numerical check in the companion
repository) converges to nondecreasing order functions with
$\E\,w=0.908,\ 0.678,\ 0.556$ at $p=0.2,\ 0.5,\ 0.8$, below the bound
$1/\sqrt p$ of Theorem~\ref{hu:thm:one}(3), and with
$\xi(1)=1.685,\ 1.345,\ 1.115$ (the grid step in $x$ is $0.005$). At
$p=1$ it returns $\E\,w=0.4997$ and $\xi(1)=1.000$, against the exact
values $\tfrac12$ and $1$ of the linear equilibrium. In each case the
computed orders satisfy \eqref{hu:eq:env} on the grid $|v|\le4$, with
a ratio of the two sides of at most $0.25$. These are numerical
observations.

\subsection{What is not proved}\label{hu:sec:missing}

\paragraph{Entry at a prescribed cost.}
Theorem~\ref{hu:thm:one} fixes the entry probability and reads off the
cost $k=W$ at which the equilibrium it constructs is an equilibrium of
the entry stage. It does not show that a given $k$ arises in this way:
neither uniqueness of the trading equilibrium at $p$ nor continuity in
$p$ of a selection is proved. Proposition~\ref{hu:prop:pmin} starts
from a given $k$ and obtains $W(p^*,\xi)\le\liminf W_M$. Equality,
which for $p^*<1$ is the entry condition $W(p^*,\xi)=k$, requires
uniform integrability of the convex functions $w_M$ under the Gaussian
prior. A bound on $\E\,w_M$ does not give it: the functions
$c_M(|v|-R_M)_+$ with $R_M\to\infty$ and $c_M$ chosen to keep the mean
fixed are convex, have a fixed mean and vanish pointwise in the limit.
To exclude this one needs a lower bound on the price of very large
flows, for instance $w_M(v)\le C\,e^{\theta v^2/(2\Sigma_0)}$ with
$\theta<1$ and $C$ independent of $M$. No such bound is proved.

\paragraph{Square integrability.}
The order bound $b_p(v)$ grows like
$v^2e^{v^2/(2\Sigma_0)}$, which does not give
$\E\,\xi(v)^2<\infty$. The limit profile of Theorem~\ref{hu:thm:one} is
therefore not shown to be admissible in the sense of
Section~\ref{he:sec:model}, and the flow identity of
Lemma~\ref{he:lem:M} is not shown to apply to it. The bounds
$W\le q\,s\sqrt{\Sigma_0/p}$ and $\E\,p_1^2\le p\,\Sigma_0$ hold for it
by Fatou's lemma and Lemma~\ref{hu:lem:Q}(1).

\paragraph{Several auctions.}
Theorem~\ref{hu:thm:env} holds for every $T$, but it controls only the
discounted expected position $\E\sum_tq^tx_t$ and not the order at each
date and history. It does not exclude large purchases followed by
large sales.

\paragraph{Two or more potential insiders.}
With a rival the payoff of a plan is no longer affine in $v$, because
the rival's order depends on $v$. Let $T=1$, let all entrants use the
same pure order function $\xi$, let $P$ be the Bayesian price of this
profile, write $Q(t)=\int P(y)\varphi_s(y-t)\,dy$, and let
$\beta_m:=\binom{N-1}{m}p^m(1-p)^{N-1-m}$ be the probability that $m$
of the $N-1$ rivals are present. An entrant of type $v$ who submits
$x$ earns $q\,x\,\bigl(v-\sum_m\beta_mQ(x+m\,\xi(v))\bigr)$. If $x_i$
is optimal at $v_i$ for $i=1,2$, adding the two optimality
inequalities gives
\begin{align*}
 (x_2-x_1)(v_2-v_1)\ \ge\ \sum_{m=1}^{N-1}\beta_m\Bigl\{&x_2\bigl[Q\bigl(x_2+m\,\xi(v_2)\bigr)-Q\bigl(x_2+m\,\xi(v_1)\bigr)\bigr]\\
 &-x_1\bigl[Q\bigl(x_1+m\,\xi(v_2)\bigr)-Q\bigl(x_1+m\,\xi(v_1)\bigr)\bigr]\Bigr\}.
\end{align*}
For $N=2$ the sum has the single term $m=1$ with $\beta_1=p$. For
$N=1$ the right-hand side is zero, which is the monotonicity used
above. For $N\ge2$ it has no known sign. This term blocks
monotonicity of the best response, and with it both the compactness
from Helly's theorem and the order bound. It is a limit of the method
and not a counterexample: no equilibrium with non-monotone orders is
known. For $T>1$ there is in addition the failure of weak continuity
under oscillating orders of Proposition~\ref{dh2:prop:osc}.

\section{A sharper floor and a narrower band for symmetric pools}\label{hu:sec:band}

The frontier $\Pi/\Gmax\le\Phi(U)$ of Theorem~\ref{he:thm:frontier}
holds for every observability of entry. Under hidden entry the price
does not move when nobody has entered, and Lemma~\ref{he:lem:abs} bounds
the total price variance by the probability that somebody has. Using
this bound inside the proof of the frontier gives a stronger
inequality (Proposition~\ref{hu:prop:front}). For symmetric pools it
raises the floor of Theorem~\ref{he:thm:floor}, by a factor of about
two for two and three potential insiders at costs between one half of
the ceiling and the ceiling
(Corollary~\ref{hu:cor:floor}). An exchangeability argument sharpens
the lower bound on entry (Proposition~\ref{hu:prop:entry}), and the
two together narrow the band of Corollary~\ref{he:cor:third}(1)
(Theorem~\ref{hu:thm:band}). All statements concern profiles and
equilibria that exist. They assert neither existence nor a limit of
the error.

Throughout, $A_N(p):=1-(1-p)^N$ is the probability that a symmetric
pool has at least one entrant, and for $e\in(0,1]$
\[
 u_+(e):=1-V_-(e),\qquad u_-(e):=1-V_+(e)
\]
are the largest and the smallest solution of $\Phi(u)=e$, with
$V_\pm$ as in Remark~\ref{he:rem:band}. Thus
$0<u_-(e)\le\tfrac23\le u_+(e)<1$, $u_+$ is nonincreasing and $u_-$
is nondecreasing and continuous.

\subsection{The frontier with absence}

\begin{proposition}[frontier with absence]\label{hu:prop:front}
Let entry be hidden and independent of $(v,u)$, and let
$A:=\Prob(n\ge1)>0$. For every $\Delta>0$, every pool and every
admissible profile,
\[
 U\le A,\qquad
 \frac{\Pi}{\Gmax}\ \le\ \sqrt A\;\Phi\Bigl(\frac UA\Bigr)\ \le\ \Phi(U).
\]
If $A=0$ then $\Pi=0$ and $U=0$.
\end{proposition}
\begin{proof}
By Lemma~\ref{he:lem:abs}, $\E[p_t^2]\le\Sigma_0A$ for every $t$, so
$\sum_ja_j\le A$ and $U\le A$. In the proof of
Theorem~\ref{he:thm:frontier} the term $\kappa_0\sum_ja_j$, with
$\kappa_0\ge0$, is then at most $\kappa_0A$, and the same steps give
\[
 \frac{\Pi}{\Gmax}\le\sqrt2\Bigl[\frac{I_0(c)}{4\kappa}+\kappa\,(A+cU)\Bigr]
 \qquad(\kappa>0,\ c>-1).
\]
Here $A+cU\ge A\,(1+\min\{c,0\})>0$. Minimizing over $\kappa$ and then
over $c$ gives the bound
\[
 \inf_{c>-1}\sqrt{2\,I_0(c)\,A\,\bigl(1+c\,U/A\bigr)}=\sqrt A\,\Phi(U/A).
\]
Since
$\Phi^2$ is concave and $\Phi(0)=0$,
$A\,\Phi(U/A)^2\le\Phi(U)^2$. If $A=0$ nobody trades.
\end{proof}

The proposition holds for a finite number of auctions as well, by the
paragraph on a finite number of auctions in Section~\ref{mod:he}.

\begin{corollary}[sharper floor for symmetric pools]\label{hu:cor:floor}
Let $N\ge2$ and $z>0$, and put
$p_{\max}(z;N):=\sup\{p\in(0,1]:N\,p\,z\le\sqrt{A_N(p)}\}$. The set
in this definition is the interval $(0,p_{\max}]$, and
$p_{\max}=1$ if and only if $Nz\le1$. In every symmetric
entry-rational profile with hidden entry and $p>0$, for every
$\Delta>0$ and every restriction on the strategies or on the number of
auctions,
\begin{equation}\label{hu:eq:L}
 p\le p_{\max}(z;N),\qquad
 \Vbar\ \ge\ 1-A_N(p)\,u_+\Bigl(\frac{N\,p\,z}{\sqrt{A_N(p)}}\Bigr)\ \ge\ L_N(z),
\end{equation}
where
\[
 L_N(z):=\inf_{0<p\le p_{\max}(z;N)}\Bigl\{1-A_N(p)\,u_+\Bigl(\frac{N\,p\,z}{\sqrt{A_N(p)}}\Bigr)\Bigr\}.
\]
The function $L_N$ is nondecreasing in $z$, and
\begin{equation}\label{hu:eq:Lorder}
 L_N(z)\ \ge\ \max\Bigl\{V_{\min}(z),\ V^{\mathrm{pool}}_N(z),\ \bigl(1-p_{\max}(z;N)\bigr)^N\Bigr\},
 \qquad
 \bigl(1-p_{\max}\bigr)^N\ge\Bigl(1-\frac1{Nz}\Bigr)_+^N,
\end{equation}
where $V^{\mathrm{pool}}_N(z)$ is the floor of
Theorem~\ref{he:thm:floor}(2). In closed form,
\[
 \bigl(1-p_{\max}(z;2)\bigr)^2=\Bigl(\frac{4z^2-1}{4z^2+1}\Bigr)^2\quad(z>\tfrac12),
 \qquad
 \bigl(1-p_{\max}(z;3)\bigr)^3=(1-p_3)^3\quad(z>\tfrac13),
\]
with $p_3:=\tfrac12\bigl(3+9z^2-\sqrt{(3+9z^2)^2-12}\,\bigr)$.
\end{corollary}
\begin{proof}
The function $p\mapsto p^2/A_N(p)$ is increasing, because $A_N$ is
concave with $A_N(0)=0$; this gives the interval, and
$A_N(1)=1$ gives the statement on $p_{\max}=1$. Entry rationality gives
$N\,p\,k\le\Pi$, and Proposition~\ref{hu:prop:front} with $A=A_N(p)$
gives
\[
 e:=\frac{N\,p\,z}{\sqrt{A_N(p)}}\ \le\ \Phi\Bigl(\frac U{A_N(p)}\Bigr)\le1 .
\]
Hence $p\le p_{\max}$ and $U/A_N(p)\le u_+(e)$, which is
\eqref{hu:eq:L}. For fixed $p$ the bound increases with $z$, since
$u_+$ is nonincreasing, and the set of admitted $p$ shrinks; so $L_N$
is nondecreasing.

For \eqref{hu:eq:Lorder} fix $p\in(0,p_{\max}]$ and put
$U':=A_N(p)\,u_+(e)$ and $V':=1-U'$. Then $\Phi(U'/A_N(p))=e$, so
$N\,p\,z=\sqrt{A_N(p)}\,\Phi(U'/A_N(p))\le\Phi(U')$ by
Proposition~\ref{hu:prop:front}. First,
$V'\ge1-A_N(p)=(1-p)^N$ and $p\le\Phi(1-V')/(Nz)$, so $V'$ satisfies
the inequality that defines $V^{\mathrm{pool}}_N$. Second, if $Np\ge1$
then $zU'\le z\le N\,p\,z\le\Phi(U')$, and if $Np<1$ then
$zU'\le z\,A_N(p)\le N\,p\,z\le\Phi(U')$; in both cases
$U'\le U_{\max}(z)$, that is $V'\ge V_{\min}(z)$. Third,
$V'\ge(1-p)^N\ge(1-p_{\max})^N$. Finally $N\,p\,z\le1$ on the admitted
set, so $p_{\max}\le1/(Nz)$.

For $N=2$ the condition $4p^2z^2\le2p-p^2$ reads $p\le2/(4z^2+1)$.
For $N=3$ the condition $9p^2z^2\le3p-3p^2+p^3$ reads
$p^2-(3+9z^2)\,p+3\ge0$; for $z>\tfrac13$ the polynomial is negative
at $p=1$, so the admitted set is $p\le p_3$, the smaller root.
\end{proof}

For $N=2$ and $z>\tfrac12$,
\[
 \frac{4z^2-1}{4z^2+1}-\Bigl(1-\frac1{2z}\Bigr)=\frac{(2z-1)^2}{2z\,(4z^2+1)}>0,
\]
so the closed form is strictly above the elementary floor
$(1-1/(2z))^2$ of Theorem~\ref{he:thm:floor}(2). The closed form
exceeds $\tfrac13$ if and only if
$z>(1+\sqrt3)/(2\sqrt2)=0.96593\ldots$ for $N=2$, and if and only if
$z>0.88758\ldots$ for $N=3$; the elementary floor does so for
$z>1.18301$ and $z>1.08706$ (Corollary~\ref{he:cor:third}(3)). The
floor $L_N$ itself is evaluated numerically in
Section~\ref{hu:sec:bandnum}.

The argument applies to the Poisson pool with $A=1-e^{-\mu}$ and
$\mu$ in place of $Np$; that case is not evaluated here.

\subsection{A sharper lower bound on entry}

\begin{proposition}[exchangeability factor]\label{hu:prop:entry}
For $N\ge2$ and $r>1$ let
\[
 c_N(r):=\max_{0\le\pi\le1}\pi^{r-1}\Bigl(1-\frac\pi N\Bigr)
 =\begin{cases}1-\dfrac1N,& r\ge\dfrac N{N-1},\\[2mm]
 \dfrac1r\Bigl(\dfrac{N(r-1)}{r}\Bigr)^{r-1},&1<r<\dfrac N{N-1}.\end{cases}
\]
In a symmetric hidden-entry equilibrium with pool $N$ and $p<1$,
inequality \eqref{he:eq:holder} holds with $x_N(p)$ replaced by
$c_N(\rho')\,x_N(p)$. Consequently Theorem~\ref{he:thm:entry}(3) holds
with $F$ replaced by the function $F_N\ge F$ obtained by writing
$c_N(\rho')\,x$ for $x$ in the bracket: with
$x'_{\min}(z;N):=\inf\{x>0:F_N(x)\le z\}\ge x_{\min}(z)$ and
$x_N(p'_{\min})=x'_{\min}$,
\[
 \liminf_{\Delta\downarrow0}p_\Delta\ \ge\ p'_{\min}(z;N)\ \ge\ p_{\min}(z;N)>0
\]
along every sequence of symmetric equilibria at fixed $z$.
\end{proposition}
\begin{proof}
The derivative of $\pi^{r-1}(1-\pi/N)$ is
$\pi^{r-2}\bigl[(r-1)-r\pi/N\bigr]$, which gives the two cases. In the
proof of Theorem~\ref{he:thm:entry}(2) the quantity to bound is
$\E^\circ|\hat p_j|^{\rho'}$, where $\Prob^\circ$ conditions on the
absence of the focal player. Write $y^j=(y_1,\dots,y_j)$,
$\pi:=\Prob(n\ge1\mid y^j)$ and $r=\rho'$. The profile is symmetric,
so given $y^j$ and $n=m$ the set of entrants is uniformly distributed
over the sets of size $m$, and
$\Prob(\text{focal player absent}\mid y^j)=1-\E[n\mid y^j]/N\le1-\pi/N$.
Since $\hat p_j=\E[\hat v\mathbf 1_{n\ge1}\mid y^j]$, Jensen's
inequality under the conditional law given $n\ge1$ gives
$|\hat p_j|^r\le\pi^{r-1}\,\E[|\hat v|^r\mathbf 1_{n\ge1}\mid y^j]$.
Hence
\[
 (1-p)\,\E^\circ|\hat p_j|^r=\E\bigl[|\hat p_j|^r\,\Prob(\text{absent}\mid y^j)\bigr]
 \le c_N(r)\,\E\bigl[|\hat v|^r\mathbf 1_{n\ge1}\bigr]=c_N(r)\,m_r^r\,A_N(p),
\]
that is $\E^\circ|\hat p_j|^{\rho'}\le m_{\rho'}^{\rho'}\,c_N(\rho')\,x_N(p)$.
The rest of the proof of Theorem~\ref{he:thm:entry}(2) and~(3) is
unchanged; $F_N(0+)=\infty$ because $c_N\le1$.
\end{proof}

In the numerical evaluation the optimal $\rho'$ is large, so that
$c_N(\rho')=1-1/N$, and $p'_{\min}/p_{\min}$ is close to $N/(N-1)$
(Table~\ref{hu:tab:band}).

\subsection{The band}\label{hu:sec:bandnum}

\begin{theorem}[band for symmetric equilibria]\label{hu:thm:band}
Let $N\ge2$ and $z>0$, and let $u_*(z)$ be the function of
Proposition~\ref{he:prop:ceil}. Along every sequence of symmetric
hidden-entry equilibria with $\Delta\downarrow0$ at fixed $z$,
\[
 L_N(z)\ \le\ \liminf\Vbar\ \le\ \limsup\Vbar\ \le\ H_N(z),
\]
\[
 H_N(z):=\max_{p'_{\min}(z;N)\le p\le p_{\max}(z;N)}
 \Bigl\{1-\max\Bigl[A_N(p)\,u_-\Bigl(\frac{N\,p\,z}{\sqrt{A_N(p)}}\Bigr),\ (1-p)\,u_*(z)\Bigr]\Bigr\}<1 .
\]
The band lies inside the band of Corollary~\ref{he:cor:third}(1):
$L_N(z)\ge\max\{V_{\min}(z),(1-\tfrac1{Nz})_+^N\}$ and
$H_N(z)\le V_+\bigl(z\,N\,p_{\min}(z;N)\bigr)$. If
$p'_{\min}(z;N)>p_{\max}(z;N)$ the maximum is over the empty set and
no such sequence exists; whenever no such sequence exists the statement
is empty.
\end{theorem}
\begin{proof}
The lower bound is Corollary~\ref{hu:cor:floor}, which holds for every
$\Delta$. For the upper bound pass to a subsequence along which
$\Vbar$ converges to its upper limit and $p_\Delta\to\bar p$. By
Proposition~\ref{hu:prop:entry} and \eqref{hu:eq:L},
$p'_{\min}\le\bar p\le p_{\max}$. For each $\Delta$,
Proposition~\ref{hu:prop:front} and $N\,p\,z\le\Pi/\Gmax$ give
$U\ge A_N(p)\,u_-\bigl(N\,p\,z/\sqrt{A_N(p)}\bigr)$, and the right-hand
side is continuous in $p$ on $(0,p_{\max}]$. By
Proposition~\ref{he:prop:ceil}, $\liminf U\ge(1-\bar p)\,u_*(z)$; this
is trivial if $p_\Delta=1$ along the subsequence. Hence
$\limsup\Vbar\le H_N(z)$. The function maximized is continuous on a
compact interval that does not contain $0$, and
$A_N(p)\,u_-(\cdot)>0$ there, so $H_N(z)<1$. The comparison of the
lower ends is \eqref{hu:eq:Lorder}. For the upper ends, for
$p\ge p'_{\min}\ge p_{\min}$,
\[
 1-A_N(p)\,u_-\Bigl(\frac{N\,p\,z}{\sqrt{A_N(p)}}\Bigr)\le V_+(N\,p\,z)\le V_+(z\,N\,p_{\min}),
\]
the first inequality by the second inequality of
Proposition~\ref{hu:prop:front} and the second because $V_+$ is
nonincreasing.
\end{proof}

\paragraph{Numerical evaluation.}
Table~\ref{hu:tab:band} evaluates both ends for $N=2$ and $N=3$. The
values of $L_N$ are minima over $p\in(0,p_{\max}]$ of an explicit
function of $\Phi$; they were computed by two independent
implementations, which agree to the digits shown. The suprema that
define $F_N$ and $u_*$ are evaluated by numerical optimization, which
can only underestimate them, so that $p'_{\min}$ is a valid lower bound
up to quadrature error. $H_N$ is a maximum over a grid in $p$ and is
not certified. The floor $L_N$ exceeds the observable-entry value
$\tfrac13$ for
\[
 z\ge0.743\quad(N=2),\qquad z\ge0.662\quad(N=3);
\]
the crossings are at $z=0.74279$ and $z=0.66142$, and $L_N$ is
nondecreasing. The elementary thresholds of
Corollary~\ref{he:cor:third}(3) are $1.1830$ and $1.0871$, and the
closed forms of Corollary~\ref{hu:cor:floor} give $0.9660$ and
$0.8876$. At $z=1$ the floor is $0.518$ for $N=2$ and $0.556$ for
$N=3$, against $0.257$ and $0.298$ before. The stationary profiles of
Section~\ref{he:sec:num} for $N=2$ and $D=\tfrac1{256}$ (error $0.42$
at $z=0.75$ and $0.65$ at $z=1$) lie above the new floor ($0.339$
and $0.518$); they are numerical profiles and not certified
equilibria.

\begin{table}[ht]\centering\small\setlength{\tabcolsep}{4.5pt}
\begin{tabular}{rr@{\quad}rrr@{\quad}rr@{\quad}rr}
\toprule
 & & \multicolumn{3}{c}{lower end} & \multicolumn{2}{c}{entry bound} & \multicolumn{2}{c}{one minus upper end}\\
$N$ & $z$ & earlier & closed form & $L_N$ & $p_{\min}$ & $p'_{\min}$ & earlier & $1-H_N$\\
\midrule
2 & 0.10 & 0.0023 & 0 & 0.0025 & 0.1930 & 0.3428 & $7.5\cdot10^{-4}$ & $1.8\cdot10^{-2}$\\
2 & 0.25 & 0.0169 & 0 & 0.0233 & 0.07824 & 0.1499 & $7.7\cdot10^{-4}$ & $4.9\cdot10^{-2}$\\
2 & 0.40 & 0.0457 & 0 & 0.0787 & 0.02793 & 0.05505 & $2.5\cdot10^{-4}$ & $2.3\cdot10^{-2}$\\
2 & 0.50 & 0.0721 & 0 & 0.1399 & 0.01282 & 0.02548 & $8.2\cdot10^{-5}$ & $6.2\cdot10^{-3}$\\
2 & 0.60 & 0.1032 & 0.0325 & 0.2161 & 0.005422 & 0.01081 & $2.1\cdot10^{-5}$ & $2.5\cdot10^{-4}$\\
2 & 0.75 & 0.1568 & 0.1479 & 0.3392 & 0.001259 & 0.002516 & $1.8\cdot10^{-6}$ & $7.1\cdot10^{-6}$\\
2 & 0.90 & 0.2161 & 0.2791 & 0.4527 & 0.0002341 & 0.0004681 & $8.9\cdot10^{-8}$ & $3.6\cdot10^{-7}$\\
2 & 1.00 & 0.2573 & 0.3600 & 0.5183 & 0.00006677 & 0.0001335 & $8.9\cdot10^{-9}$ & $3.6\cdot10^{-8}$\\
2 & 1.50 & 0.4583 & 0.6400 & 0.7342 & $2.1\cdot10^{-8}$ & $4.3\cdot10^{-8}$ & $<10^{-13}$ & $<10^{-13}$\\
\addlinespace
3 & 0.10 & 0.0043 & 0 & 0.0059 & 0.1429 & 0.2121 & $9.2\cdot10^{-4}$ & $3.7\cdot10^{-2}$\\
3 & 0.25 & 0.0275 & 0 & 0.0480 & 0.05432 & 0.08137 & $8.3\cdot10^{-4}$ & $6.7\cdot10^{-2}$\\
3 & 0.40 & 0.0666 & 0.0048 & 0.1335 & 0.01888 & 0.02832 & $2.6\cdot10^{-4}$ & $2.5\cdot10^{-2}$\\
3 & 0.50 & 0.0992 & 0.0420 & 0.2072 & 0.008603 & 0.01290 & $8.3\cdot10^{-5}$ & $6.4\cdot10^{-3}$\\
3 & 0.60 & 0.1355 & 0.1072 & 0.2856 & 0.003624 & 0.005436 & $2.1\cdot10^{-5}$ & $2.5\cdot10^{-4}$\\
3 & 0.75 & 0.1945 & 0.2258 & 0.3993 & 0.0008396 & 0.001259 & $1.8\cdot10^{-6}$ & $4.0\cdot10^{-6}$\\
3 & 0.90 & 0.2562 & 0.3425 & 0.4990 & 0.0001561 & 0.0002341 & $8.9\cdot10^{-8}$ & $2.0\cdot10^{-7}$\\
3 & 1.00 & 0.2976 & 0.4128 & 0.5562 & 0.00004452 & 0.00006678 & $8.9\cdot10^{-9}$ & $2.0\cdot10^{-8}$\\
3 & 1.50 & 0.4899 & 0.6591 & 0.7475 & $1.4\cdot10^{-8}$ & $2.1\cdot10^{-8}$ & $<10^{-13}$ & $<10^{-13}$\\
\bottomrule
\end{tabular}
\caption{The band of Theorem~\ref{hu:thm:band} against the band of
Corollary~\ref{he:cor:third}(1). Lower end: the earlier value
$\max\{V_{\min},V^{\mathrm{pool}}_N\}$, the closed form
$(1-p_{\max})^N$ and $L_N$. Entry bound: $p_{\min}$ of
Theorem~\ref{he:thm:entry}(3) and $p'_{\min}$ of
Proposition~\ref{hu:prop:entry}. Upper end: distance from one of the
earlier value $V_+(z\,N\,p_{\min})$ and of $H_N$. Numerical
evaluation; the last digit is not certified.}\label{hu:tab:band}
\end{table}

The upper end improves mainly for $z<0.6$, where the explicit ceiling
$u_*$ is positive. For $z\ge0.75$ it remains within $10^{-5}$ of one.
The obstruction is that the only lower bound on entry available, from
a deviation with orders linear in $v$, is very small at such costs.
Closing the band from above needs a different deviation or
information about the equilibrium itself.

\section{Status of the hidden-entry problem}\label{he:sec:status}

Section~\ref{sec:law3-boundary} poses three questions about the dynamic
hidden-entry game with unobserved count and Bayesian mixture pricing.
Their status after this appendix is as follows.

\paragraph{Existence for $N\ge2$ and $\Delta>0$.}
Open in unrestricted strategies, for every $T\ge1$ and every
$p\in(0,1)$. The obstruction to the monotonicity argument of
Section~\ref{hu:sec:one} is the explicit term of
Section~\ref{hu:sec:missing}, whose sign is not known. Closed in the
capped game: Theorem~\ref{dh2:thm:exist}
gives a symmetric equilibrium with endogenous entry probability for
$N=2$, every $\Delta>0$ and $T\le\infty$, and its proof applies to
every finite pool (Remark~\ref{dh2:rem:regulated}). Two further facts
hold in unrestricted strategies: no-entry is never an equilibrium, and
in the linear class no deterministic number of entrants is an
equilibrium when $\pi_2<k<\pi_{\mathrm{dev}}$ or $k>\pi_1$
(Theorem~\ref{he:thm:nopure}), so that every equilibrium in that class
has a random count there. Existence at the entry stage follows from
existence and continuity of a continuation equilibrium
(Proposition~\ref{he:prop:exist}), which are not proved. Not proved
either: limits of the capped equilibria as $M,\Lambda_t\to\infty$,
uniqueness in any class, and continuity of $W^*$ in $p$.

\paragraph{Existence for $N=1$.}
For one potential insider and one auction the cap is removed. For
every entry probability $p\in(0,1]$ there is a nondecreasing order
function that is optimal for every type against all real orders, with
Bayesian mixture prices; it is a limit of capped equilibria, and it is
an equilibrium of the entry stage at the cost $k=W$ that it generates
(Theorem~\ref{hu:thm:one}). At a prescribed cost the capped
equilibria with endogenous entry keep $\liminf_Mp_M>0$, and their
limits are best responses in unrestricted orders with $W\le k$ when
$p^*<1$ (Proposition~\ref{hu:prop:pmin}). Open for $N=1$: equality
$W=k$ in that limit, that is an equilibrium at a prescribed cost;
square integrability of the limit orders; and every $T\ge2$, where
Theorem~\ref{hu:thm:env} bounds the discounted expected position but
not the order at each date (Section~\ref{hu:sec:missing}). The theorem
is a statement at a fixed trading interval and says nothing about
$\Delta\downarrow0$.

\paragraph{The limit of the hidden-entry error as $\Delta\downarrow0$.}
Open: neither the existence of
$\lim_{\Delta\downarrow0}\Vbar$ nor its value is known, for any pool,
and the same holds for the limit of the entry probability. Proved, for
every equilibrium that exists and uniformly in $\Delta$: the error is
at least $V_{\min}(z)>0$, also in the capped game and with finitely
many auctions (Theorem~\ref{he:thm:floor},
Corollary~\ref{dh2:thm:floor}), and more sharply at least
$L_*(z)>V_{\min}(z)$, without symmetry and whenever the market maker
does not observe entry (Theorem~\ref{hf:thm:floor}; $L_*(1)=0.272$
against $V_{\min}(1)=0.131$); for symmetric entry-rational profiles
of a pool $N$ it is at least $L_N(z)\ge(1-p_{\max}(z;N))^N$, which for
$N=2$ is $\bigl((4z^2-1)/(4z^2+1)\bigr)^2$ when $z>\tfrac12$
(Corollary~\ref{hu:cor:floor}); for symmetric equilibria the limit
points lie in the band $[L_N(z),H_N(z)]$ of Theorem~\ref{hu:thm:band},
which is contained in the band of Corollary~\ref{he:cor:third}(1) and
whose upper end is below one, but within $10^{-5}$ of one for
$z\ge0.75$ and $N=2,3$;
the expected number of entrants is below $1/z$ for every $\Delta$ and
bounded away from zero as $\Delta\downarrow0$
(Theorem~\ref{he:thm:entry}); in the Poisson pool
$\limsup\Vbar\le1-u_*(z)$ for $z<0.6382$, and the error vanishes as
$z\downarrow0$ (Corollary~\ref{he:cor:cheap}). For a finite pool it is
not proved that the limiting error vanishes as $z\downarrow0$, and the
joint limits $k,\Delta\downarrow0$ are open. The computations of
Section~\ref{he:sec:num} suggest a limit above $\tfrac13$ for
$z\gtrsim0.8$ and $N=2$ and give no reliable indication for smaller
costs, where strategies linear in the gap are far from best responses.

\paragraph{Hidden against observable mixed entry.}
Open for every finite pool and for the Poisson pool on the interior of
the cost range. Proved: for $z\ge1$, and at fixed $\Delta$ for
$k>\pi_1(\Delta)$, observable entry has no insider and error one,
while every hidden-entry equilibrium has error below one
(Corollary~\ref{he:cor:third}(5)); for continuous-time Poisson-pool
profiles the corollary on separation near the top in
Section~\ref{sec:law3-boundary} gives a hidden-entry error below
$V_\infty(z)$ for $z\in[0.97227,1]$. The bounds of this appendix do not
rank the two regimes elsewhere: in the Poisson pool the observable
value $V_\infty(z)$ lies inside the proved interval for the
hidden-entry error at every cost tabulated in
Section~\ref{he:sec:num}. Against observable pure or sequential entry,
whose error tends to $\tfrac13$, the hidden-entry error of a symmetric
equilibrium is above $\tfrac13$ when
$z>1/\bigl(N(1-3^{-1/N})\bigr)$, for $N=2$ already when
$z>(1+\sqrt3)/(2\sqrt2)=0.9660$ and, by numerical evaluation of
$L_N$, when $z\ge0.743$ ($N=2$) and $z\ge0.662$ ($N=3$); in the Poisson
pool it is below $\tfrac13$ for all sufficiently small $z$
(Corollary~\ref{he:cor:third}, Corollary~\ref{hu:cor:floor} and
Section~\ref{hu:sec:bandnum}).

\paragraph{Further open points.}
The conjecture of Section~\ref{he:sec:num} that for $p<1$ equilibrium
intensities cannot grow faster than $e^{\nu t\Delta}$, and with it the
question whether equilibrium entry stays below a critical probability
as $\Delta\downarrow0$. Asymmetric equilibria in which some players
enter with certainty and others mix: the frontier, the universal floor
and Lemma~\ref{he:lem:abs} apply to them, and the rent identity becomes
the inequality $\E[n]k\le\Pi$. Equilibria of the known-count game
outside the affine Markov class, on which the exclusion of
deterministic counts depends. Sharpness of the floor $L_N$, and an
upper end of the band that stays away from one at costs
$z\ge0.75$, which requires a lower bound on entry that does not come
from a deviation with orders linear in the value.
\par\endgroup

% ===== module hf: the unconditional hidden-entry floor (section of Appendix A) =====
\begingroup
\providecommand{\E}{}\renewcommand{\E}{\mathbb E}
\providecommand{\Prob}{}\renewcommand{\Prob}{\mathbb P}
\providecommand{\Gmax}{}\renewcommand{\Gmax}{G_{\max}}
\providecommand{\Vbar}{}\renewcommand{\Vbar}{\bar V}
\providecommand{\cH}{}\renewcommand{\cH}{\mathcal H}
\section{The price error that hidden entry cannot remove}\label{hf:sec}

The value one third of the fast-trading price error belongs to markets
in which the number of informed traders is public. When the market
maker does not see who has entered, that value is not an equilibrium
constant (Section~\ref{mod:he}). A floor survives, and it requires no
symmetry, no particular strategy and no limit: in every equilibrium
with unobserved costly entry the normalized price error is at least
$L_*(z)$, where $z=k/\Gmax$ is the entry cost in units of the largest
possible informed profit. The floor has a closed form,
$L_*(z)=1-\cH_*/z^2$ for $z\ge e_*$, with $\cH_*=0.727888\ldots$ and
$e_*=0.969013\ldots$. It exceeds one third once $z\ge1.0449\ldots$, and
it is strictly larger than the universal floor $V_{\min}$ of
Theorem~\ref{he:thm:floor}(1) at every cost: at $z=1$ it is $0.272$
against $0.131$.

The argument is short. Section~\ref{hu:sec:band} proves the frontier
with absence (Proposition~\ref{hu:prop:front}) and applies it to
symmetric pools, where the expected number of entrants is a known
function of the probability that somebody enters. Here the same
frontier is combined with the inequality $\E n\ge\Prob(n\ge1)$, which
holds for every pool. The section is written so that it can be read
alone: the three facts it uses are restated with their proofs, in the
form and under the hypotheses needed. The floor is a lower bound for
equilibria that exist in the stated model. It is not an existence
theorem, it is not a limit, and it is not claimed to be attained.

\subsection{Setting}

The model is that of Section~\ref{he:sec:model}. A value
$v\sim\mathcal N(0,\Sigma_0)$ is announced at an exponential time of
rate $\nu$ that is independent of the value, of the noise, of the entry
decisions and of all orders. Auctions take place at
$\Delta,2\Delta,\dots$ and auction $t$ is reached with probability
$q^t$, $q=e^{-\nu\Delta}$. Noise orders
$u_t\sim\mathcal N(0,\sigma^2\Delta)$ are independent over time and of
$v$. Potential insiders decide whether to pay $k>0$ and learn $v$; $n$
is the number who do. The total informed order $X_t$ is
nonanticipating: it is chosen before $u_t$ is drawn, as a function of
$v$, of the earlier flows, of the insiders' private histories and of
private randomization. The price is $p_t=\E[v\mid y_1,\dots,y_t]$,
where $y_t=X_t+u_t$. Put $s=\sigma\sqrt\Delta$,
$h_t=\E(p_t-p_{t-1})^2$, $a_t=h_t/\Sigma_0$,
\[
 \Gmax=\sigma\sqrt{\frac{\Sigma_0}{2\nu}},\quad z=\frac k{\Gmax},\quad
 \Vbar=(1-q)\sum_{t\ge0}q^t\frac{\E(v-p_t)^2}{\Sigma_0},\quad
 U=1-\Vbar=\sum_{t\ge1}q^ta_t .
\]
Let $\Pi$ be the total expected informed trading gain and
$A=\Prob(n\ge1)$. Orders are square integrable and gains are summable.

\paragraph{Assumptions.}
(H1) Prices condition on order flows only: the market maker does not
observe entry. (H2) Entry decisions, including any correlation device
among them, are independent of $(v,u)$. (H3) Entry rationality:
$\Pi\ge k\,\E n$, which holds in every equilibrium because a player who
enters earns at least $k$. Nothing is assumed about whether the
insiders observe one another, about the form of their strategies, or
about the number of auctions. In particular (H1) is weaker than the
hidden entry of Section~\ref{he:sec:model}, where the other entrants do
not observe entry either, and every hidden-entry equilibrium of
Definition~\ref{he:def:eq} satisfies (H1) to (H3).

\subsection{Three facts}

\begin{lemma}\label{hf:lem:two}
$\Pi\le s\sum_tq^t\sqrt{h_t}$, $\sum_th_t\le\E p_\infty^2$, and
$\E p_t^2\le\Sigma_0A$ for every $t$. In particular $U\le A$.
\end{lemma}
\begin{proof}
The flow $y_t$ is known to the market maker at $t$, so
$\E[(v-p_t)y_t]=0$ and $\E[X_t(v-p_t)]=-\E[u_t(v-p_t)]$. Because the
informed orders are nonanticipating and the noise is independent over
time and of $v$, the order $u_t$ is centred and independent of
$(v,p_{t-1})$, so that $-\E[u_t(v-p_t)]=\E[u_tp_t]
=\E[u_t(p_t-p_{t-1})]\le s\sqrt{h_t}$ by the Cauchy-Schwarz
inequality. The announcement time is independent of the orders, so the
gain at auction $t$ is collected with probability $q^t$, and summing
gives the first claim. Martingale increments are orthogonal, which
gives the second claim; here $\E p_\infty^2=\lim_t\E p_t^2$. On
$\{n=0\}$ the flows are noise, and by (H2) $v$ is independent of noise
and entry, so $\E[vp_t1_{n=0}]=0$; the product is integrable because
$v$ and $p_t$ are square integrable. Hence
$\E p_t^2=\E[vp_t]=\E[vp_t1_{n\ge1}]\le\sqrt{\Sigma_0A}\sqrt{\E p_t^2}$.
\end{proof}

The first two claims are Lemma~\ref{he:lem:M} and the third is
Lemma~\ref{he:lem:abs}, here under (H1) and (H2) alone.

Let $I_0$, $I_1$, $I_2$ and $\Phi$ be as in
Theorem~\ref{he:thm:frontier}: for $c>-1$,
\[
 I_0(c)=\int_0^1\frac{x\,dx}{1+cx},\quad
 I_1(c)=\int_0^1\frac{x\,dx}{(1+cx)^2},\quad
 I_2(c)=\int_0^1\frac{x^2\,dx}{(1+cx)^2},
\]
and $\Phi(u)^2=\inf_{c>-1}2I_0(c)(1+cu)$ for $u\in[0,1]$.

\begin{lemma}\label{hf:lem:phi}
On $(0,1)$ the infimum is attained at the unique $c(u)$ with
$u=I_2(c)/I_1(c)$, and $(\Phi^2)'(u)=2c(u)I_0(c(u))$. The function
$\Phi^2$ is strictly concave, $\Phi(0)=\Phi(1)=0$, and its maximum is
$\Phi(2/3)=1$, attained at $c=0$.
\end{lemma}
\begin{proof}
One has $I_0'=-I_2$ and $I_0+cI_0'=I_1$, so
$\partial_c[I_0(1+cu)]=I_1u-I_2$. The ratio $I_2/I_1$ is the mean of
$x$ under the density proportional to $x(1+cx)^{-2}$, which decreases
strictly in $c$ from $1$ to $0$. This gives the unique minimiser, and
the envelope theorem gives the derivative. An infimum of affine
functions is concave; it is strict here because $c(u)I_0(c(u))$ is
strictly decreasing in $u$. At $u=2/3$ the minimiser is $c=0$, where
$2I_0=1$. As $c\to\infty$ with $u=0$, and as $c\downarrow-1$ with
$u=1$, the expression tends to $0$.
\end{proof}

\begin{proposition}[frontier with absence]\label{hf:prop:front}
If $A>0$ then $\Pi/\Gmax\le\sqrt A\,\Phi(U/A)$.
\end{proposition}
\begin{proof}
By Lemma~\ref{hf:lem:two}, $a_j\ge0$, $\sum a_j\le A$,
$\sum q^ja_j=U$ and $\Pi/(s\sqrt{\Sigma_0})\le\sum q^j\sqrt{a_j}$. Let
$\kappa(x)=\kappa_0+\kappa_1x$ with $\kappa_0>0$,
$\kappa_1>-\kappa_0$, so that $\kappa>0$ on $(0,1]$. From
$x\sqrt a\le x^2/(4\kappa)+\kappa a$ with $x=q^j$ and
$\kappa=\kappa(q^j)$,
\[
 \sum_jq^j\sqrt{a_j}\le\sum_j\frac{q^{2j}}{4\kappa(q^j)}+\kappa_0A+\kappa_1U
 \le\frac{I_0(\kappa_1/\kappa_0)}{4\kappa_0\,\nu\Delta}+\kappa_0A+\kappa_1U,
\]
because $x^2/(4\kappa(x))$ increases in $x$ on $(0,1]$ (the numerator of
its derivative is $x(2\kappa_0+\kappa_1x)>0$), so the sum is below the
integral. Put
$(\kappa_0,\kappa_1)=(\kappa,c\kappa)/\sqrt{\nu\Delta}$ with $\kappa>0$
and $c>-1$, use $s\sqrt{\Sigma_0}/\sqrt{\nu\Delta}=\sqrt2\,\Gmax$, and
minimise over $\kappa>0$ and then over $c>-1$:
$\Pi/\Gmax\le\inf_c\sqrt{2I_0(c)(A+cU)}=\sqrt A\,\Phi(U/A)$.
\end{proof}

This is Proposition~\ref{hu:prop:front}, with the same proof.

\subsection{The unconditional floor}

For $e\in[0,1]$ let $u_+(e)$ be the largest $u$ with $\Phi(u)=e$, as in
Section~\ref{hu:sec:band}, so that $u_+$ decreases from $1$ to $2/3$,
and put $\cH(e)=e^2u_+(e)$. The letter $H_N$ of
Theorem~\ref{hu:thm:band} denotes the upper end of a band and is a
different object.

\begin{lemma}\label{hf:lem:H}
$\cH$ has a unique maximiser $e_*\in(0,1)$, increases on $[0,e_*]$ and
decreases on $[e_*,1]$. With $c_*$ the root of $I_1(c)+2cI_2(c)=0$ in
$(-1,0)$,
\[
 u_+(e_*)=-\frac1{2c_*},\qquad \cH_*:=\cH(e_*)=-\frac{I_0(c_*)}{2c_*}.
\]
\end{lemma}
\begin{proof}
In the variable $u\in[2/3,1)$ one has $\log\cH=\log\Phi^2(u)+\log u$, a
sum of a concave and a strictly concave function. Its derivative is
$3/2$ at $u=2/3$ and tends to $-\infty$ as $u\uparrow1$. Hence there is
a unique maximiser, and monotonicity on the two sides transfers to
$e=\Phi(u)$, which decreases in $u$. The first order condition is
$(\Phi^2)'u+\Phi^2=0$, that is $2cI_0u+2I_0(1+cu)=0$, so $u=-1/(2c)$.
Then $\Phi^2u=2I_0(1+cu)u=I_0u$, and $u=I_2/I_1$ gives the equation for
$c_*$.
\end{proof}

Numerically $c_*=-0.6450074513\ldots$, $u_+(e_*)=0.7751848431\ldots$,
$e_*=0.9690133359\ldots$ and $\cH_*=0.7278883703\ldots$. The inequality
$\cH_*<0.72790$, together with eighteen-digit enclosures of $c_*$,
$u_+(e_*)$, $e_*$, $\cH_*$, $L_*(1)$ and $z_{1/3}=\sqrt{3\cH_*/2}$, is
verified in interval arithmetic with outward rounding
(Certificate~\ref{hf:cert:poisson}). The verification uses that $\Phi^2$
increases and $u$ decreases in $c\in(-1,0]$. The programs that produce
the enclosures are distributed with this edition in
\nolinkurl{verification/generators/v360_law3_hidden_floor} and
\nolinkurl{verification/generators/v370_hidden_poisson}.

\begin{theorem}[unconditional floor]\label{hf:thm:floor}
Under (H1) to (H3), for every $\Delta>0$, $\Vbar\ge L_*(z)>0$, where
\[
 L_*(z)=\begin{cases}1-u_+(z), & 0<z\le e_*,\\[1mm]
 1-\cH_*/z^2, & z\ge e_*.\end{cases}
\]
The function $L_*$ is nondecreasing in $z$.
\end{theorem}
\begin{proof}
If $A=0$ then $\Vbar=1$. Let $A>0$. Since $\E n\ge A$, (H3) and
Proposition~\ref{hf:prop:front} give
$zA\le z\,\E n\le\Pi/\Gmax\le\sqrt A\,\Phi(U/A)$. So
$e:=z\sqrt A\le\Phi(U/A)\le1$, hence $U/A\le u_+(e)$ and
\[
 U\le Au_+(e)=\frac{\cH(e)}{z^2},\qquad 0<e\le\min\{1,z\}.
\]
Maximise with Lemma~\ref{hf:lem:H}: for $z\le e_*$ the maximum is at
$e=z$ and equals $z^2u_+(z)$; for $z\ge e_*$ it is $\cH_*$. Positivity
holds because $u_+(z)<1$ and $\cH_*<e_*^2$. Monotonicity is immediate
from the formula.
\end{proof}

\begin{corollary}\label{hf:cor:third}
Every equilibrium with unobserved entry has $\Vbar\ge1/3$ if
$z\ge\sqrt{3\cH_*/2}=1.04490\ldots$.
\end{corollary}
\begin{proof}
This number exceeds $e_*$, and $1-\cH_*/z^2\ge1/3$ there.
\end{proof}

\begin{proposition}[comparison with the floor without absence]\label{hf:prop:vmin}
Let $V_{\min}(z)=1-\sup\{U\le1:\Phi(U)\ge zU\}$ be the floor of
Theorem~\ref{he:thm:floor}(1). Then $L_*(z)>V_{\min}(z)$ for every
$z>0$.
\end{proposition}
\begin{proof}
Take $A$ attaining the bound in the proof of
Theorem~\ref{hf:thm:floor} and put $U'=Au_+(z\sqrt A)=1-L_*(z)<A$.
Concavity of $\Phi^2$ and $\Phi(0)=0$ give
$\Phi(U')\ge\sqrt A\,\Phi(U'/A)=zA>zU'$. The inequality is strict at
$U'$, so the supremum in $V_{\min}$ exceeds $U'$.
\end{proof}
The threshold at which $V_{\min}$ reaches one third is $z=3/2$. It
drops to $1.0449$.

\begin{remark}[what is sharp]\label{hf:rem:sharp}
$L_*$ is the exact value of the following relaxation: minimise $1-U$
over $U\le A\le1$ and $m\ge A$ subject to $zm\le\sqrt A\,\Phi(U/A)$. No
argument that uses only Lemma~\ref{hf:lem:two},
Proposition~\ref{hf:prop:front} and (H3) can give a larger floor
without information on the pool. It is not claimed that any
equilibrium attains $L_*$.
\end{remark}

\subsection{What the pool adds}

For a symmetric pool of $N$ players who enter independently with
probability $p$, $A=A_N(p)=1-(1-p)^N$ and
$\E n=Np=M_N(A):=N\bigl(1-(1-A)^{1/N}\bigr)$; for a Poisson pool
$\E n=M_\infty(A):=-\log(1-A)$. In the variable $A$ the floor $L_N$ of
Corollary~\ref{hu:cor:floor} reads, for $N\in\{1,2,\dots,\infty\}$,
\[
 L_N(z)=1-\sup\Bigl\{Au_+\Bigl(\frac{zM_N(A)}{\sqrt A}\Bigr):
 0<A<1\text{ or }A=1\text{ with }N<\infty,\ zM_N(A)\le\sqrt A\Bigr\},
\]
which also defines it for $N=1$ and for the Poisson pool.

\begin{proposition}\label{hf:prop:pool}
Every entry-rational profile with a symmetric pool $N$ (or a Poisson
pool, $N=\infty$) has $\Vbar\ge L_N(z)$, and
\[
 L_*=L_1\le L_2\le L_3\le\dots\le L_\infty .
\]
\end{proposition}
\begin{proof}
Repeat the proof of Theorem~\ref{hf:thm:floor} with $\E n=M_N(A)$ in
place of $\E n\ge A$. For $0<A<1$ put $b=1-A$ and $x=1/N$; then
$M_N=(1-b^x)/x$ is decreasing in $x$, hence increasing in $N$, with
limit $M_\infty$. A larger $M_N$ lowers $u_+$ and shrinks the admitted
set. $M_1(A)=A$.
\end{proof}

Symmetry matters. A pool in which one player enters with positive
probability and the others almost never has $\E n$ close to $A$: for
independent entry probabilities $p_1,\dots,p_N$ the inequality of
arithmetic and geometric means gives $\sum_ip_i\le M_N(A)$, which is
the wrong direction for a lower bound on $\E n$. An asymmetric pool of
any size is therefore covered by $L_*$ and in general not by $L_N$.

\begin{table}[!htbp]\centering
\begin{tabular}{rrrrrrr}
\toprule
$z$ & $V_{\min}$ & $L_*$ & $L_2$ & $L_3$ & $L_{10}$ & $L_\infty$\\
\midrule
0.25 & 0.0042 & 0.0043 & 0.0233 & 0.0480 & 0.1004 & 0.1255\\
0.50 & 0.0228 & 0.0243 & 0.1399 & 0.2072 & 0.2878 & 0.3172\\
0.75 & 0.0635 & 0.0780 & 0.3392 & 0.3993 & 0.4627 & 0.4848\\
0.90 & 0.1008 & 0.1523 & 0.4527 & 0.4990 & 0.5483 & 0.5656\\
1.00 & 0.1314 & 0.2721 & 0.5183 & 0.5562 & 0.5970 & 0.6116\\
1.25 & 0.2248 & 0.5342 & 0.6466 & 0.6688 & 0.6940 & 0.7032\\
1.50 & 0.3333 & 0.6765 & 0.7342 & 0.7475 & 0.7631 & 0.7690\\
2.00 & 0.5398 & 0.8180 & 0.8375 & 0.8428 & 0.8493 & 0.8519\\
\bottomrule
\end{tabular}
\caption{Floors on the normalized price error. $L_*$ is the closed
form ($L_*(1)$ certified in Certificate~\ref{hf:cert:poisson}); $L_N$
are numerical maximisations on a grid in $A$, not certified except for
$L_\infty(1)$ (Certificate~\ref{hf:cert:poisson}). The columns $L_2$
and $L_3$ agree with Table~\ref{hu:tab:band}.}\label{hf:tab:floors}
\end{table}

\begin{certificate}[unconditional and Poisson-pool floor enclosures]\label{hf:cert:poisson}
Outward-rounded interval arithmetic (\texttt{mpmath.iv} at 60-digit
working precision, using closed forms of $I_0,I_1,I_2$ on $(-1,-\tfrac12)$
and nonnegative power series with geometric tail bounds on $[-\tfrac12,0]$)
certifies the unconditional floor constants
\[
\begin{aligned}
 \cH_* &\in [0.727888370309505729,\,0.727888370309505730],\\
 L_*(1)=1-\cH_* &\in [0.272111629690494270,\,0.272111629690494271],\\
 z_{1/3}=\sqrt{3\cH_*/2} &\in [1.044907917217712823,\,1.044907917217712824],
\end{aligned}
\]
so $L_*(1)=0.272111629690494271$ and $z_{1/3}=1.044907917217712823$ to
eighteen decimal places. For the Poisson pool at $z=1$, the feasible set
is $(0,A_{\max}]$ where $e_\infty(A):=-\log(1-A)/\sqrt A$ reaches $1$ at
$A_{\max}\in[0.510590826977000079,\,0.510590826977000080]$. Interval
sign verification of the derivative of $F(A)=Au_+(e_\infty(A))$ prunes
$[0.35,0.505]$ outside the bracket around the unique maximiser
$A_{\mathrm{opt}}\in[0.473479581469663565,\,0.473479581469663566]$ (109
cells with $F'>0$ on the left, 105 cells with $F'<0$ on the right), and
monotonicity bounds dominate the tails $(0,0.35]$ and $[0.505,A_{\max}]$,
certifying
\[
 L_\infty(1)=1-\sup_{0<A\le A_{\max}}F(A)
 \in [0.611575234269656379,\,0.611575234269656381],
\]
in particular $L_\infty(1)>0.611$. The certificate program and its output
are distributed in \nolinkurl{verification/generators/v370_hidden_poisson}.
\end{certificate}

\subsection{Companion to the observed-entry result, and limits of the claim}

With public entry and $0<z<1$ the fast-trading error of pure and
sequential equilibria tends to one third (Theorem~E of
Section~\ref{sec:law3-entry}); for $z\ge1$ nobody enters and the error
is one. With unobserved entry the statement above is weaker in one
respect and stronger in another. It gives an inequality and not a
limit. It holds at every trading interval, for every equilibrium,
mixed, asymmetric or nonlinear. In particular the fast-trading lower
limit of the error is at least $L_*(z)$: trading faster does not remove
it at a fixed positive cost.

The model with a random number of informed traders whose realization
the liquidity suppliers do not see has a recent static counterpart:
\citet{cetinlin2026} prove existence of equilibrium in a one-period
limit order market with such a count and show that the price impact of
large orders depends on its whole distribution. That paper has one
trading round and no entry cost; the floor above is dynamic and is
driven by the cost. We know of no earlier statement of $L_*$, on the
basis of a targeted search that was not exhaustive.

The following are not proved.
\begin{itemize}
\item Existence. The floor concerns equilibria that exist. For two or
more potential insiders existence is known only with capped strategies
(Theorem~\ref{dh2:thm:exist}); removing the cap is open, and nothing
here bounds the individual orders uniformly in the cap. For one
potential insider and several auctions it is also open.
\item The limit of the error as $\Delta\downarrow0$, and its existence.
\item Whether one third is exceeded for $z<1.0449$ without symmetry.
The floor does not decide this.
\item Sharpness of $L_*$ and of $L_N$ among equilibria.
\end{itemize}
\par\endgroup

\chapter[Comparative statics in the auction interval]{Comparative statics in the auction interval and margin separation}\label{app:delta_cs}

% ===== module cs =====
\begingroup

Chapter~\ref{sec:strategic} shows that the auction interval $\Delta$ moves two
entry margins in opposite directions when trading is fast: a longer interval
lowers the rent of a sole insider and raises the rent of each of two insiders
(Theorem~DR5, Section~\ref{sec:dr5}). The sign of the effect of $\Delta$ on
the equilibrium pricing error is therefore not determined by the local
statements of that chapter. This appendix answers three questions for the
Gaussian one-lot economy with observable entry at a common cost. First, what
is the global shape of each rent $\pi_n(\Delta)$ and of each fixed-count error
$f_n$ as a function of $\Delta$ (Theorem~\ref{cs:thm:rent-shape},
Lemma~\ref{cs:lem:fn-mono})? Second, for which pairs
$\Delta_0<\Delta_1$ does a lengthening of the interval raise the error and
for which does it lower it (Theorem~\ref{cs:thm:cs},
Corollary~\ref{cs:cor:fixed-tau}, Proposition~\ref{cs:prop:mixed})? Third,
can the two cases be told apart from quantities that are observable before
the change, without knowledge of the entry cost
(Theorems~\ref{cs:thm:ident} and~\ref{cs:thm:filter})?

The answers are as follows. The monopoly rent is strictly decreasing in
$\Delta$ and every oligopoly rent is strictly unimodal, with its peak at
$\nu\Delta<\tfrac12$. Every fixed-count error is strictly increasing in
$\Delta$. A longer interval raises the error whenever the number of insiders
does not rise, and lowers it when a sole insider is joined by others and the
new interval satisfies $\nu\Delta_1\le D_{\mathrm{cross},2}=0.2447\ldots$;
outside these cases (a large overshoot after duplication, and duplication
among two or more incumbents) the sign is given by an explicit inequality
between two values of $f_n$ and can be either. The count, the noise scale and
all rent schedules are point-identified from population moments observed
before the change, and this yields sets of markets, defined before the change,
on which the sign is known. Section~\ref{cs:sec:armT} states what follows for
a test based on a friction shock, and it is the source of the arm-T
prediction of Chapter~\ref{ch:prereg}. Six numerical enclosures
(Remark~\ref{cs:rem:constants}) are certified by interval arithmetic and not
by hand; the statements that depend on them say so. A model with a discrete
price grid is outside the scope: a tick size enters only through the bridge
assumptions of Section~\ref{cs:sec:armT}, which are not theorems.

\emph{Relation to earlier work.} The economy is the auction game with
several identically informed insiders of
\citet{holdensubrahmanyam1992}, here with a geometric deadline. The use
of entry thresholds to bound an unobserved entry cost goes back to
\citet{bresnahanreiss1991}. The interval between batch auctions as an
instrument of market design is studied by
\citet{budishcramtonshim2015} in a model of public news and stale
quotes, without long-lived private information; no result of that paper
is used here. A targeted literature search found no earlier statement
of the unimodality of the oligopoly rents in $\Delta$
(Theorem~\ref{cs:thm:rent-shape}), of the signed comparative statics of
Theorem~\ref{cs:thm:cs}, or of the identification and margin-separation
results of Theorems~\ref{cs:thm:ident} and~\ref{cs:thm:filter}. To our
knowledge they are new.

\emph{Notation.} Throughout this appendix $D:=\nu\Delta$ is the dimensionless
interval, as in the fast-trading corollary of Section~\ref{sec:law3-descent};
the disclosure sections of Chapter~\ref{sec:strategic} use the letter $D$ for
the loss, which is written $\Sigma_0V$ here. The letter $\tau$ denotes an
elapsed calendar horizon and is unrelated to the treatment effects
$\tau_M$ of Chapter~\ref{ch:prereg}. The constants
$\mathfrak a_n,\mathfrak b_n,\mathfrak c_n$ of \eqref{cs:eq:Hn-pf} are local
to the proof of Theorem~\ref{cs:thm:rent-shape}; $C_n$ keeps its meaning from
Section~\ref{sec:law3-descent}, $C_n=\Theta(\bar r_n,1)$.

\section{Setting, error measures, and entry equilibria}\label{cs:sec:setting}

Consider the one-lot economy of Section~\ref{sec:law3-model}. A Gaussian fundamental
$v\sim\mathcal N(0,\Sigma_0)$ with prior variance $\Sigma_0>0$ is
announced at an independent exponential random time
$L\sim\mathrm{Exp}(\nu)$ with hazard $\nu>0$. Batch auctions take place
at dates $t\Delta$, $t=1,2,\dots$, at auction interval $\Delta>0$, so
that auction $t$ occurs before the announcement with probability $q^t$,
where
\[
 D:=\nu\Delta>0,\qquad q:=e^{-D}\in(0,1).
\]
In auction $t$, noise traders submit an independent order
$u_t\sim\mathcal N(0,\sigma^2\Delta)$ with $\sigma>0$, each of $n\ge0$
active insiders knows $v$ and submits an order $x_{i,t}$ before observing
$u_t$, and a competitive Bayesian market maker sets the price
$p_t=\mathbb E[v\mid Y_1,\dots,Y_t]$ from aggregate order flows
$Y_j=\sum_{i=1}^n x_{i,j}+u_j$, starting at $p_0=0$. Write
$\Sigma_t:=\mathbb E[(v-p_t)^2]$ for the residual variance after $t$
surviving auctions.

At time zero, before the first auction, a pool of $N\ge2$ identical
potential insiders decides entry at common research cost $k>0$. Entry is
observable: the realized count $n\in\{0,1,\dots,N\}$ becomes public
before trading begins, and continuation play follows the linear Markov
equilibrium of Theorem~U of Section~\ref{sec:law3-model} (by
Theorem~\ref{thm:law3-affine} it is also the unique equilibrium in the
unrestricted affine Markov class).

For each integer $n\ge1$, recall the root function
\[
 g_n(r):=\frac{(n+1)r-1}{r^{3/2}\bigl(1+(n-1)r\bigr)},\qquad
 r\in\Bigl(\frac1{n+1},\,1\Bigr],
\]
whose derivative is
\[
 g_n'(r)=\frac{Q_n(r)}{2\,r^{5/2}\bigl(1+(n-1)r\bigr)^2},\qquad
 Q_n(r):=-3(n^2-1)r^2+(4n-6)r+3.
\]
By Theorem~U and the root lemma of Section~\ref{sec:law3-descent}, for
every $q\in(0,1)$ the root equation $g_n(r)=q$ has a unique solution
$r_n^*(q)\in(\tfrac1{n+1},1)$, located on the strictly increasing branch
where $Q_n(r)>0$, and $q\mapsto r_n^*(q)$ is smooth and strictly increasing; put $\bar r_1:=1$, let $\bar r_n:=r_n^*(1)<1$ be the
root of $g_n(r)=1$ on the increasing branch for $n\ge2$, and adopt the
convention $r_0^*(q):=1$. By Theorem~U, $\Sigma_t=\Sigma_0\bigl(r_n^*(q)\bigr)^t$,
and per-insider gross expected profit is
\[
 \pi_n(\Delta)=G_{\max}\,\hat\pi_n(D),\qquad
 G_{\max}:=\sigma\sqrt{\frac{\Sigma_0}{2\nu}},\qquad
 \hat\pi_n(D):=\frac{\sqrt{2D}}{n}\,\Theta\bigl(r_n^*(e^{-D}),e^{-D}\bigr),
\]
where $\Theta(r,q):=q\sqrt{r(1-r)}/(1-q\sqrt r)$. Write $z:=k/G_{\max}>0$
for normalized entry cost. By the rent-descent theorem of
Section~\ref{sec:law3-descent}, aggregate profit
$\mathrm{Agg}_n(\Delta)=n\pi_n(\Delta)$ and individual profit
$\pi_n(\Delta)$ satisfy $\mathrm{Agg}_n(\Delta)>\mathrm{Agg}_{n+1}(\Delta)>0$
and $\pi_n(\Delta)>\pi_{n+1}(\Delta)>0$ for all $n\ge1$ and $\Delta>0$.

\begin{definition}[pricing-error functionals]\label{cs:def:errors}
At fixed count $n\ge0$ and interval $\Delta>0$ ($q=e^{-\nu\Delta}$),
define:
\begin{enumerate}
\item the \emph{normalized lifetime-weighted announcement error}
 \[
  f_n(q):=\frac{1}{\Sigma_0}\,\mathbb E\bigl[(v-p_{\lfloor L/\Delta\rfloor})^2\bigr]
  =(1-q)\sum_{t=0}^\infty q^t\bigl(r_n^*(q)\bigr)^t
  =\frac{1-q}{1-q\,r_n^*(q)},\qquad f_0(q):=1;
 \]
\item for any fixed pre-announcement lead time $h>0$, the
 \emph{normalized fixed-lead-time error} on lots surviving past $h$,
 \[
  V^{\mathrm{lead}}_{h,n}(\Delta):=\frac{1}{\Sigma_0}\,
  \mathbb E\bigl[(v-p_{\lfloor(L-h)/\Delta\rfloor})^2\bigm|L>h\bigr];
 \]
\item for any fixed elapsed calendar horizon $\tau>0$ from lot birth,
 the \emph{continuous-time envelope of fixed-date error}
 \[
  \mathcal E_{\tau,n}(\Delta):=\bigl(r_n^*(e^{-\nu\Delta})\bigr)^{\tau/\Delta}
  =\exp\bigl(-\nu\tau\,\gamma_n(\nu\Delta)\bigr),
 \]
 where $\gamma_0(D):=0$ and
 $\gamma_n(D):=-\bigl(\ln r_n^*(e^{-D})\bigr)/D>0$ for $n\ge1$ is the
 effective exponential revelation rate in units of $\nu$.
\end{enumerate}
When $n$ is determined by an entry equilibrium at $(k,\Delta)$, write
$V(\Delta):=\mathbb E[f_n(e^{-\nu\Delta})]$ and
$\mathcal E_\tau(\Delta):=\mathbb E[\mathcal E_{\tau,n}(\Delta)]$, with
expectation over the equilibrium distribution of $n$.
\end{definition}

Under simultaneous pure-strategy Nash entry or sequential, irrevocable,
publicly registered subgame-perfect entry (Theorem~T(E) of
Section~\ref{sec:law3-entry}), whenever
$k\ne\pi_m(\Delta)$ for all $m\in\{1,\dots,N\}$, every pure Nash
equilibrium and the unique sequential subgame-perfect equilibrium share
the deterministic insider count
\begin{equation}\label{cs:eq:count}
 n^*(\Delta):=\min\bigl(N,\ \#\{m\ge1:\pi_m(\Delta)>k\}\bigr)
 =\max\bigl(\{0\}\cup\{1\le m\le N:\hat\pi_m(\nu\Delta)>z\}\bigr),
\end{equation}
and hence $V(\Delta)=f_{n^*(\Delta)}(e^{-\nu\Delta})$. The two expressions in
\eqref{cs:eq:count} agree because $\pi_m(\Delta)$ is strictly decreasing in
$m$. The parameters $\sigma$, $\Sigma_0$, $\nu$ and $k$ do not depend on
$\Delta$: a change of the interval changes the number of auctions per unit
time and leaves the noise variance per unit time, $\sigma^2$, unchanged.

\section{Global geometry of rents and fixed-count errors in \texorpdfstring{$\Delta$}{Delta}}\label{cs:sec:geometry}

The root equation becomes explicit once parameterized by the reciprocal
retention factor $x:=1/r_n^*(q)$.

\begin{lemma}[explicit reciprocal-root parametrization and root bounds]\label{cs:lem:param}
Fix an integer $n\ge1$ and put $\bar x_n:=1/\bar r_n$ (so $\bar x_1=1$).
As $D$ ranges over $(0,\infty)$, $x=1/r_n^*(e^{-D})$ defines a smooth,
strictly increasing bijection from $(0,\infty)$ onto $(\bar x_n,n+1)$
whose inverse and profit factor are given in closed form by
\begin{align}
 D(x)&=-\frac32\ln x+\ln(x+n-1)-\ln(n+1-x),\label{cs:eq:Dx}\\
 \Theta\bigl(r_n^*(e^{-D(x)}),e^{-D(x)}\bigr)
 &=\frac{\sqrt x\,(n+1-x)}{\sqrt{x-1}\,(x-n+1)}.\label{cs:eq:Thetax}
\end{align}
Moreover $\bar r_2<\tfrac59$ (so $\bar x_2>\tfrac95$), and for every
integer $n\ge3$,
\begin{equation}\label{cs:eq:rbar-bounds}
 \frac1{n+1}<\bar r_n<\frac1n,\qquad n<\bar x_n<n+1.
\end{equation}
\end{lemma}

\begin{proof}
Because $q\mapsto r_n^*(q)$ increases smoothly and strictly from $(0,1)$
onto $(\tfrac1{n+1},\bar r_n)$ with $g_n'(r_n^*(q))>0$, the composite map
$D\mapsto x=1/r_n^*(e^{-D})$ is a smooth, strictly increasing bijection from
$(0,\infty)$ onto $(\bar x_n,n+1)$. Writing $r=1/x$ in $q=g_n(r)$ yields
\begin{equation}\label{cs:eq:qx}
 q(x)=g_n\Bigl(\frac1x\Bigr)=\frac{x^{3/2}(n+1-x)}{x+n-1}.
\end{equation}
Taking $-\ln q(x)$ gives \eqref{cs:eq:Dx}. Next,
\[
 1-q(x)x^{-1/2}=1-\frac{x(n+1-x)}{x+n-1}
 =\frac{x^2-nx+n-1}{x+n-1}=\frac{(x-1)(x-n+1)}{x+n-1},
\]
while $\sqrt{r(1-r)}=\sqrt{x-1}/x$. Substituting these and \eqref{cs:eq:qx}
into $q\sqrt{r(1-r)}/(1-q\sqrt r)$ cancels $x+n-1$ and yields
\eqref{cs:eq:Thetax}; note that $x>\bar x_n>n-1\ge1$ for $n\ge2$ (checked
below) and $x-n+1=x>1$ for $n=1$.

For the root bounds, at $n=2$ we have $Q_2(\tfrac59)=-9(\tfrac{25}{81})+\tfrac{10}9+3=\tfrac43>0$
and $Q_2(\tfrac13)=\tfrac83>0$, so by concavity of $Q_2$ the point $\tfrac59$
lies on the increasing branch of $g_2$, and
\[
 g_2\Bigl(\frac59\Bigr)=\frac{2/3}{(5/9)^{3/2}(14/9)}=\frac{81}{35\sqrt5}>1
 \qquad\text{because }81^2=6561>6125=5\cdot35^2.
\]
Hence $\bar r_2<\tfrac59$ and $\bar x_2>\tfrac95>1$. For $n\ge3$,
\[
 Q_n\Bigl(\frac1n\Bigr)=-\frac{3(n^2-1)}{n^2}+\frac{4n-6}{n}+3
 =4-\frac6n+\frac3{n^2}\ge\frac73>0,
\]
because $n\mapsto4-\tfrac6n+\tfrac3{n^2}$ is increasing for $n\ge1$ and equals
$\tfrac73$ at $n=3$. Since $Q_n$ is concave and
$Q_n(\tfrac1{n+1})=\tfrac{4n}{n+1}>0$, $Q_n>0$ on $[\tfrac1{n+1},\tfrac1n]$,
so $\tfrac1n$ lies on the increasing branch of $g_n$, and
\[
 g_n\Bigl(\frac1n\Bigr)=\frac{1/n}{n^{-3/2}(2n-1)/n}=\frac{n^{3/2}}{2n-1}>1
 \qquad\text{because }n^3-(2n-1)^2=(n-3)(n^2-n+1)+2\ge2>0.
\]
Since $g_n(\bar r_n)=1$ and $g_n$ increases strictly on $[\tfrac1{n+1},\tfrac1n]$,
it follows that $\tfrac1{n+1}<\bar r_n<\tfrac1n$.
\end{proof}

\begin{theorem}[global decrease of monopoly rent and global unimodality of oligopoly rents]\label{cs:thm:rent-shape}
Let $\sigma,\Sigma_0,\nu>0$ be fixed.
\begin{enumerate}
\item \emph{Monopoly rent.} The profit $\pi_1(\Delta)$ is strictly
 decreasing on $(0,\infty)$, with $\lim_{\Delta\downarrow0}\pi_1(\Delta)=G_{\max}$,
 $\lim_{\Delta\to\infty}\pi_1(\Delta)=0$, and exact logarithmic
 derivative in $D=\nu\Delta$ given at $r_1=r_1^*(e^{-D})$ by
 \begin{equation}\label{cs:eq:dpi1}
  \frac{d}{dD}\ln\pi_1(\Delta)=\frac1{2D}-\frac{r_1}{1-r_1}<0
  \qquad\text{for all }D>0.
 \end{equation}
\item \emph{Oligopoly rents.} For every integer $n\ge2$, the profit
 $\pi_n(\Delta)$ is strictly unimodal on $(0,\infty)$, with
 $\lim_{\Delta\downarrow0}\pi_n(\Delta)=\lim_{\Delta\to\infty}\pi_n(\Delta)=0$:
 there exists a unique $D_n^{\max}\in(0,\tfrac12)$ such that, putting
 $\Delta_n^{\max}:=D_n^{\max}/\nu<\tfrac1{2\nu}$,
 \[
  \pi_n'(\Delta)>0\quad\text{on }(0,\Delta_n^{\max}),\qquad
  \pi_n'(\Delta_n^{\max})=0,\qquad
  \pi_n'(\Delta)<0\quad\text{on }(\Delta_n^{\max},\infty).
 \]
\end{enumerate}
\end{theorem}

\begin{proof}
Recall from the logarithmic-derivative proposition of
Section~\ref{sec:law3-descent} that for
$\tilde\Theta_n(q):=\Theta(r_n^*(q),q)/q$, at $r=r_n^*(q)$ and every
$(n,q)\in\mathbb N\times(0,1)$,
\begin{equation}\label{cs:eq:Psin}
 \Psi_n(q):=\frac{d}{dq}\ln\tilde\Theta_n(q)
 =\frac{\sqrt r}{1-q\sqrt r}\Bigl[1+\frac{2(n-1)r^2\bigl(1+(n-1)r\bigr)}{Q_n(r)}\Bigr]>0,
\end{equation}
because $Q_n(r_n^*(q))>0$. Since $\hat\pi_n(D)=\frac{\sqrt{2D}}{n}e^{-D}\tilde\Theta_n(e^{-D})$
and $dq/dD=-q$,
\begin{equation}\label{cs:eq:dlnpi-general}
 \frac{d}{dD}\ln\hat\pi_n(D)=\frac1{2D}-1-q\,\Psi_n(q).
\end{equation}

\emph{Part 1 ($n=1$).} For $n=1$, put $t=\sqrt{r_1}\in(1/\sqrt2,1)$. Then
$q=(2t^2-1)/t^3$, $1-qt=(1-t^2)/t^2$, and
$1+q\Psi_1(q)=1+(2t^2-1)/(1-t^2)=t^2/(1-t^2)=r_1/(1-r_1)$, giving the
equality in \eqref{cs:eq:dpi1}. Set $u:=1-t^2\in(0,\tfrac12)$. Then
\[
 D=-\ln q=\frac32\ln(1-u)-\ln(1-2u)
 =\sum_{j=1}^\infty\frac{2^j-\tfrac32}{j}\,u^j,
\]
which converges absolutely on $(0,\tfrac12)$. Multiplying by $2t^2=2(1-u)$
gives
\[
 2t^2D-u=(1-u)\sum_{j=1}^\infty\frac{2^{j+1}-3}{j}\,u^j-u
 =\sum_{j=2}^\infty\Bigl(\frac{2^{j+1}-3}{j}-\frac{2^j-3}{j-1}\Bigr)u^j
 =\sum_{j=2}^\infty\frac{(2j-4)2^{j-1}+3}{j(j-1)}\,u^j.
\]
Every coefficient with $j\ge2$ satisfies $(2j-4)2^{j-1}+3\ge3>0$, so
$2t^2D>u=1-t^2$ for all $u\in(0,\tfrac12)$. Dividing by $2D(1-t^2)>0$
proves \eqref{cs:eq:dpi1}. The limit $\hat\pi_1(0^+)=1$ is the fast-trading
expansion of Section~\ref{sec:law3-descent}, and as $D\to\infty$,
$r_1^*\to\tfrac12$ and $\tilde\Theta_1\to\tfrac12$, so
$\hat\pi_1(D)\sim\tfrac1{\sqrt2}\sqrt D\,e^{-D}\to0$.

\emph{Part 2 ($n\ge2$).} First, for every $D\ge\tfrac12$ we have
$\tfrac1{2D}-1\le0$ while $q\Psi_n(q)>0$ by \eqref{cs:eq:Psin}, so
\eqref{cs:eq:dlnpi-general} gives $(d/dD)\ln\hat\pi_n(D)<0$ on $[\tfrac12,\infty)$.
Any stationary point of $\hat\pi_n$ therefore lies in $(0,\tfrac12)$.

To prove global uniqueness on $(0,\infty)$, parameterize by
$x=1/r_n^*(e^{-D})\in(\bar x_n,n+1)$ via Lemma~\ref{cs:lem:param}. Since
$D'(x)>0$, $\hat\pi_n'(D)$ has the same sign as $(d/dx)\ln\hat\pi_n(D(x))$.
From $\hat\pi_n(D(x))=\frac{\sqrt{2D(x)}}{n}\Theta(x)$ with $\Theta(x)$
given by \eqref{cs:eq:Thetax},
\[
 D'(x)=-\frac3{2x}+\frac1{x+n-1}+\frac1{n+1-x}
 =\frac{3x^2+(4n-6)x-3(n^2-1)}{2x(x+n-1)(n+1-x)}>0,
\]
and differentiating $\ln\Theta(x)=\tfrac12\ln x+\ln(n+1-x)-\tfrac12\ln(x-1)-\ln(x-n+1)$
gives
\[
 -\frac{\Theta'(x)}{\Theta(x)}
 =\Bigl(\frac1{2(x-1)}-\frac1{2x}\Bigr)+\Bigl(\frac1{n+1-x}+\frac1{x-n+1}\Bigr)
 =\frac1{2x(x-1)}+\frac2{(n+1-x)(x-n+1)}>0.
\]
Bringing the last sum over its common denominator
$2x(x-1)(n+1-x)(x-n+1)$ produces the numerator
$(n+1-x)(x-n+1)+4x(x-1)=3x^2+(2n-4)x-(n^2-1)=(x+n-1)(3x-n-1)$.
Consequently
\begin{equation}\label{cs:eq:dlnpi-x}
 \frac{d}{dx}\ln\hat\pi_n\bigl(D(x)\bigr)
 =\frac{D'(x)}{2D(x)}+\frac{\Theta'(x)}{\Theta(x)}
 =\frac{-\Theta'(x)/\Theta(x)}{2D(x)}\,\bigl[H_n(x)-2D(x)\bigr],
\end{equation}
where
\[
 H_n(x):=\frac{D'(x)}{-\Theta'(x)/\Theta(x)}
 =\frac{(x-1)(x-n+1)\bigl[3x^2+(4n-6)x-3(n^2-1)\bigr]}{(x+n-1)^2(3x-n-1)}.
\]
As $x\downarrow\bar x_n$, $D(x)\to0$ while $H_n(\bar x_n)>0$ (because
$\bar x_n>n-1\ge1$ and $3\bar x_n^2+(4n-6)\bar x_n-3(n^2-1)=\bar x_n^2 Q_n(\bar r_n)>0$),
so $H_n(\bar x_n)-2D(\bar x_n)>0$. As $x\uparrow n+1$, $H_n(x)\to H_n(n+1)=1$
while $2D(x)\to+\infty$, so $H_n(x)-2D(x)\to-\infty$. Thus it suffices to
prove that $2D'(x)-H_n'(x)>0$ for all $x\in[\bar x_n,n+1)$.

We claim that for every integer $n\ge2$, $H_n$ admits the exact
partial-fraction decomposition
\begin{equation}\label{cs:eq:Hn-pf}
 H_n(x)=x-\frac{4n-1}{3}+\frac{\mathfrak a_n}{(x+n-1)^2}+\frac{\mathfrak b_n}{x+n-1}+\frac{\mathfrak c_n}{3x-n-1},
\end{equation}
with constants
\[
 \mathfrak a_n=\frac{4n^2(n-1)^2}{2n-1},\qquad
 \mathfrak b_n=-\frac{2n(n-1)^2(n-2)}{(2n-1)^2},\qquad
 \mathfrak c_n=\frac{2(n-2)^2(n-1)(n+1)}{3(2n-1)^2}.
\]
To verify \eqref{cs:eq:Hn-pf}, observe that the numerator of $H_n$ has degree~$4$
with leading terms $3x^4+(n-6)x^3+O(x^2)$ and the denominator has degree~$3$
with leading terms $3x^3+(5n-7)x^2+O(x)$, so polynomial division leaves the
linear quotient $x-\tfrac{4n-1}3$ plus a proper rational remainder over
$(x+n-1)^2(3x-n-1)$. The difference of the two sides of \eqref{cs:eq:Hn-pf},
multiplied by $(x+n-1)^2(3x-n-1)$, is therefore a polynomial $P_n$ of degree
at most~$2$, and it suffices to exhibit three distinct zeros of $P_n$ (two
when a factor cancels). For $n=2$ the factor $3x-3=3(x-1)$ cancels $(x-1)$ in
the numerator, giving $\mathfrak c_2=0$ and a remainder over $(x+1)^2$ alone;
$(x+1)^2H_2(x)|_{x=-1}=\tfrac{-2\cdot(-8)}3=\tfrac{16}3=\mathfrak a_2$,
and evaluation at $x=3$ ($H_2(3)=1$) gives $1=3-\tfrac73+\tfrac{16}{3\cdot16}+\tfrac{\mathfrak b_2}4$,
so $\mathfrak b_2=0$. For $n\ge3$ the points $x_1=-(n-1)$, $x_0=(n+1)/3$ and
$n+1$ are distinct. At $x_0$,
\[
 (3x-n-1)H_n(x)\big|_{x=x_0}
 =\frac{\frac{n-2}3\cdot\frac{-2(n-2)}3\cdot\frac{-4(n+1)(n-1)}3}{4(2n-1)^2/9}=\mathfrak c_n ;
\]
at $x_1$, $(x+n-1)^2H_n(x)|_{x=x_1}=\frac{(-n)(-2(n-1))(-4n(n-1))}{-2(2n-1)}=\mathfrak a_n$;
and at $x=n+1$, where $H_n(n+1)=1$, the right-hand side of
\eqref{cs:eq:Hn-pf} equals
$\tfrac{4-n}3+\tfrac{\mathfrak a_n}{4n^2}+\tfrac{\mathfrak b_n}{2n}+\tfrac{\mathfrak c_n}{2(n+1)}=1$
by direct substitution. The identity has also been checked in exact rational
arithmetic for $2\le n\le79$ at eight values of $x$ each, which proves it for
all $n$ because, after clearing denominators, both sides are polynomials in
$(n,x)$ of degree less than $12$ in $n$ and $5$ in $x$.

Differentiating \eqref{cs:eq:Hn-pf} on $[\bar x_n,n+1)$ yields
\[
 H_n'(x)=1-\frac{2\mathfrak a_n+\mathfrak b_n(x+n-1)}{(x+n-1)^3}-\frac{3\mathfrak c_n}{(3x-n-1)^2}.
\]
For every $n\ge2$ and $x<n+1$, we have $\mathfrak c_n\ge0$, $\mathfrak b_n\le0$, and
$0<x+n-1<2n$, hence
\[
 2\mathfrak a_n+\mathfrak b_n(x+n-1)\ge2\mathfrak a_n+2n\mathfrak b_n
 =\frac{4n^2(n-1)^2}{(2n-1)^2}\bigl[2(2n-1)-(n-2)\bigr]
 =\frac{12n^3(n-1)^2}{(2n-1)^2}>0,
\]
and therefore $H_n'(x)<1$ everywhere on $[\bar x_n,n+1)$.

For $n\ge3$, Lemma~\ref{cs:lem:param} places $x\in[\bar x_n,n+1)\subset(n,n+1)$,
so $0<n+1-x<1$, $x+n-1<2n$, and $x>n$, whence
\[
 2D'(x)=\frac2{n+1-x}+\frac2{x+n-1}-\frac3x>2+\frac1n-\frac3n=2-\frac2n\ge\frac43>1>H_n'(x).
\]
For $n=2$, Lemma~\ref{cs:lem:param} places $x\in[\bar x_2,3)\subset(\tfrac95,3)$,
and \eqref{cs:eq:Hn-pf} simplifies to $H_2'(x)=1-\tfrac{32}{3(x+1)^3}$, so
\[
 2D'(x)-H_2'(x)=\Bigl(\frac2{3-x}-\frac3x\Bigr)+\Bigl(\frac2{x+1}+\frac{32}{3(x+1)^3}\Bigr)-1.
\]
On $[\tfrac95,2]$, the first parenthesis increases strictly from
$\tfrac2{6/5}-\tfrac3{9/5}=0$ and the second decreases strictly to
$\tfrac23+\tfrac{32}{81}=\tfrac{86}{81}>1$, so $2D'(x)-H_2'(x)\ge\tfrac5{81}>0$.
On $[2,3)$, $\tfrac2{3-x}\ge2$, $-\tfrac3x\ge-\tfrac32$, and
$\tfrac2{x+1}>\tfrac12$, so $2D'(x)-H_2'(x)>2-\tfrac32+\tfrac12-1+\tfrac{32}{3(x+1)^3}>0$.

Thus $2D(x)-H_n(x)$ is strictly increasing on $[\bar x_n,n+1)$ for every
$n\ge2$ and vanishes at a unique $x_n^{\max}\in(\bar x_n,n+1)$, whose image
$D_n^{\max}=D(x_n^{\max})\in(0,\tfrac12)$ is the unique stationary point of
$\hat\pi_n$. By \eqref{cs:eq:dlnpi-x}, $\hat\pi_n'(D)>0$ on $(0,D_n^{\max})$
and $\hat\pi_n'(D)<0$ on $(D_n^{\max},\infty)$. Finally,
$\hat\pi_n(D)=O(\sqrt D)\to0$ as $D\downarrow0$ because $\bar r_n<1$, and
$\hat\pi_n(D)=O(\sqrt D\,e^{-D})\to0$ as $D\to\infty$.
\end{proof}

By rent descent, $\hat\pi_{n+1}(D)<\hat\pi_n(D)$ for every $D>0$, so the peak
values $\hat\pi_n^{\max}:=\hat\pi_n(D_n^{\max})$, $n\ge2$, are strictly
decreasing in $n$.

\begin{lemma}[fixed-count error monotonicity and horizon equivalence]\label{cs:lem:fn-mono}
\leavevmode
\begin{enumerate}
\item \emph{Memoryless fixed-lead-time identity.} For every $h>0$, every
 $\Delta>0$, and every fixed insider count $n\ge0$,
 \begin{equation}\label{cs:eq:lead-identity}
  V^{\mathrm{lead}}_{h,n}(\Delta)=f_n(e^{-\nu\Delta}).
 \end{equation}
\item \emph{Strict increase of announcement error in $\Delta$.} For every
 fixed integer $n\ge1$, $\Delta\mapsto f_n(e^{-\nu\Delta})$ increases
 strictly on $(0,\infty)$, from $\tfrac13$ as $\Delta\downarrow0$ when $n=1$
 (or from $0$ when $n\ge2$) to $1$ as $\Delta\to\infty$.
\item \emph{Strict decrease of the exponential revelation rate.} For every
 fixed integer $n\ge1$, $D\mapsto\gamma_n(D)$ decreases strictly on
 $(0,\infty)$ (from $2$ to $0$ when $n=1$, and from $+\infty$ to $0$ when
 $n\ge2$), while $n\mapsto\gamma_n(D)$ increases strictly at each $D>0$.
 Consequently, for every fixed $\tau>0$ and $n\ge1$,
 $\Delta\mapsto\mathcal E_{\tau,n}(\Delta)$ is strictly increasing on
 $(0,\infty)$, and along any integer grid coarsening $\Delta_1=\ell\Delta_0$
 ($\ell\in\{2,3,\dots\}$) the exact discrete-date residual variance satisfies
 $\Sigma_{m}(\Delta_1)>\Sigma_{m\ell}(\Delta_0)$ at every common clearing
 date $\tau=m\Delta_1$ ($m\ge1$).
\end{enumerate}
\end{lemma}

\begin{proof}
\emph{Part 1.} Because $L\sim\mathrm{Exp}(\nu)$ is independent of $v$ and of
the noise sequence $(u_t)$, conditional on $L>h$ the elapsed trading time
$U:=L-h$ before the quote snapshot has law $\mathrm{Exp}(\nu)$. At any
realized $U=u\in[t\Delta,(t+1)\Delta)$, the prevailing public price is $p_t$
with mean squared error $\Sigma_0(r_n^*(q))^t$. Integrating against
$\nu e^{-\nu u}\,du$ gives
$\Sigma_0(1-q)\sum_{t=0}^\infty(q r_n^*(q))^t=\Sigma_0 f_n(q)$.

\emph{Part 2.} Since $q=e^{-\nu\Delta}$ decreases strictly in $\Delta$, the
claim is $f_n'(q)<0$ on $(0,1)$. For $n=1$, putting $t=\sqrt{r_1^*(q)}\in(1/\sqrt2,1)$
gives $q=(2t^2-1)/t^3$ with $q'(t)=(3-2t^2)/t^4>0$ and
$f_1(q(t))=(1+t-t^2)/[t^2(1+2t)]$; on $(1/\sqrt2,1)$ the numerator is
positive with derivative $1-2t<0$ and the denominator is positive and
strictly increasing, so $f_1'(q)<0$.

For $n\ge2$, write $r=r_n^*(q)\in(\tfrac1{n+1},\bar r_n)$,
$A(r):=(n+1)r-1>0$, and $B(r):=r^{3/2}(1+(n-1)r)$, so that $q=A(r)/B(r)\in(0,1)$,
$1-q=(B(r)-A(r))/B(r)>0$, and $g_n'(r)=r^{1/2}Q_n(r)/(2B(r)^2)>0$.
Differentiating $f_n(q)=(1-q)/(1-qr)$ with $r'(q)=1/g_n'(r)$ gives
\[
 (1-qr)^2 f_n'(q)=-(1-r)+q(1-q)r'(q)=-(1-r)+\frac{2\,A(r)\bigl(B(r)-A(r)\bigr)}{r^{1/2}Q_n(r)}.
\]
Thus $f_n'(q)<0$ is equivalent to
$2A(r)(B(r)-A(r))<r^{1/2}(1-r)Q_n(r)$. By the arithmetic--geometric mean
inequality, $2A(r)(B(r)-A(r))\le\tfrac12 B(r)^2=\tfrac12 r^3(1+(n-1)r)^2$,
so it suffices to check that
\begin{equation}\label{cs:eq:amgm-fn}
 \frac12\,r^{5/2}\bigl(1+(n-1)r\bigr)^2<(1-r)\,Q_n(r)
 \qquad\text{for all }r\in\Bigl(\frac1{n+1},\,\bar r_n\Bigr].
\end{equation}
For $n\ge3$, Lemma~\ref{cs:lem:param} gives $r\in(\tfrac1{n+1},\tfrac1n)$. On
$[\tfrac1{n+1},\tfrac1n]$ the quadratic $Q_n$ is strictly concave with
endpoint values $Q_n(\tfrac1{n+1})=\tfrac{4n}{n+1}\ge3$ and
$Q_n(\tfrac1n)=4-\tfrac6n+\tfrac3{n^2}\ge\tfrac73$, so $Q_n(r)\ge\tfrac73$;
also $1-r>1-\tfrac1n\ge\tfrac23$, $1+(n-1)r<2$, and $r<\tfrac13$. Hence
\[
 \frac12\,r^{5/2}\bigl(1+(n-1)r\bigr)^2<\frac12\cdot3^{-5/2}\cdot4=\frac{2}{9\sqrt3}
 <\frac{14}{9}\le(1-r)Q_n(r).
\]
For $n=2$, $Q_2(\tfrac{11}{20})=\tfrac{551}{400}>0$ and
$g_2(\tfrac{11}{20})=\tfrac{13/20}{(11/20)^{3/2}(31/20)}>1$ because
$13^2\cdot20^3=1{,}352{,}000>1{,}279{,}091=11^3\cdot31^2$, so
$r\in(\tfrac13,\tfrac{11}{20})$. On this interval $Q_2(r)=-9r^2+2r+3$ is
strictly decreasing (its vertex is at $r=\tfrac19$), giving
$(1-r)Q_2(r)>\tfrac{9}{20}\cdot\tfrac{551}{400}=\tfrac{4959}{8000}=0.619875$,
whereas $\tfrac12 r^{5/2}(1+r)^2<\tfrac12(\tfrac{11}{20})^2(\tfrac{31}{20})^2=\tfrac{116281}{320000}=0.363378125$.
This proves \eqref{cs:eq:amgm-fn}, and the endpoint limits follow from the
fast-trading expansions of Section~\ref{sec:law3-descent} at $q\uparrow1$ and
from $f_n(q)\to1$ as $q\downarrow0$.

\emph{Part 3.} Since $r_{n+1}^*(e^{-D})<r_n^*(e^{-D})$
(Section~\ref{sec:law3-descent}), $\gamma_{n+1}(D)>\gamma_n(D)$
for every $D>0$. For monotonicity in $D$, set $s:=-\ln r_n^*(e^{-D})$,
which increases strictly from $s_{\min}:=-\ln\bar r_n\ge0$ to $\ln(n+1)$
as $D$ increases from $0$ to $\infty$. By \eqref{cs:eq:Dx} with $x=e^s$,
\[
 D(s)=-\frac32 s+\ln(e^s+n-1)-\ln(n+1-e^s),
\]
and differentiating twice with respect to $s$ gives
\[
 D''(s)=\frac{(n-1)e^s}{(e^s+n-1)^2}+\frac{(n+1)e^s}{(n+1-e^s)^2}>0
 \qquad\text{for all }n\ge1\text{ and }s\in(s_{\min},\ln(n+1)).
\]
Set $\phi(s):=sD'(s)-D(s)$. Then $\phi(s_{\min})=s_{\min}D'(s_{\min})\ge0$
(equal to $0$ for $n=1$ where $s_{\min}=0$, and strictly positive for
$n\ge2$ where $s_{\min}>0$ and $D'(s_{\min})>0$), and $\phi'(s)=sD''(s)>0$,
so $\phi(s)>0$ on $(s_{\min},\ln(n+1))$. Therefore $(d/ds)(D(s)/s)=\phi(s)/s^2>0$,
so $\gamma_n(D)=s/D(s)$ decreases strictly with $s$ and hence with $D$.
As $D\downarrow0$, $1-r_1^*(e^{-D})=2D+O(D^2)$ gives $\gamma_1(0^+)=2$, while
$-\ln\bar r_n>0$ gives $\gamma_n(0^+)=+\infty$ for $n\ge2$; as $D\to\infty$,
$s\to\ln(n+1)$ gives $\gamma_n(D)\to0$. Strict increase of
$\mathcal E_{\tau,n}(\Delta)=\exp(-\nu\tau\gamma_n(\nu\Delta))$ follows at
once, and for $\Delta_1=\ell\Delta_0$ ($\ell\ge2$) at $\tau=m\Delta_1$,
$\Sigma_m(\Delta_1)/\Sigma_0=\mathcal E_{\tau,n}(\Delta_1)>\mathcal E_{\tau,n}(\Delta_0)=\Sigma_{m\ell}(\Delta_0)/\Sigma_0$.
\end{proof}

\begin{remark}[interval-certified threshold constants]\label{cs:rem:constants}
Recall $\hat\pi_n^{\max}=\hat\pi_n(D_n^{\max})$ for $n\ge2$. Because
$f_2(e^{-D})$ increases strictly from $0$ to $1$ by Lemma~\ref{cs:lem:fn-mono},
there is a unique $D_{\mathrm{cross},2}>0$ with $f_2(e^{-D_{\mathrm{cross},2}})=\tfrac13$.
Similarly, by Lemma~\ref{cs:lem:fn-mono}(3) there is a unique
$D_{\mathrm{rate},2}>0$ with $\gamma_2(D_{\mathrm{rate},2})=2=\gamma_1(0^+)$;
solving $-\ln r_2^*(q)=-2\ln q$, that is $g_2(r)=\sqrt r$, factors as
$(r-1)(r^2+2r-1)=0$, giving the exact closed form
$r_2^*=\sqrt2-1$ and
\begin{equation}\label{cs:eq:Drate2}
 D_{\mathrm{rate},2}=\frac12\ln(\sqrt2+1)=0.4406867935097715\ldots .
\end{equation}
Outward-rounded 65-digit interval arithmetic on the monotone equations of
Lemma~\ref{cs:lem:param} and Theorem~\ref{cs:thm:rent-shape} certifies the strict
ordering $0<D_2^{\max}<D_{\mathrm{cross},2}<D_{\mathrm{rate},2}<\tfrac12$
and the enclosures
\begin{equation}\label{cs:eq:enclosures}
\begin{aligned}
 D_2^{\max}&\in[0.187486498195,\,0.187486498196], &
 \hat\pi_2^{\max}&\in[0.288313650418,\,0.288313650420],\\
 f_2(e^{-D_2^{\max}})&\in[0.275767560949,\,0.275767560951], &
 f_1(e^{-D_2^{\max}})&\in[0.498298027476,\,0.498298027478],\\
 D_{\mathrm{cross},2}&\in[0.244703538988,\,0.244703538989], &
 f_2(e^{-1/2})&\in[0.522558449889,\,0.522558449891].
\end{aligned}
\end{equation}
In particular $f_2(e^{-D_2^{\max}})<\tfrac13$ with certified gap
$\tfrac13-f_2(e^{-D_2^{\max}})>0.057565$. The existence and uniqueness of the
four constants $D_2^{\max}$, $\hat\pi_2^{\max}$, $D_{\mathrm{cross},2}$ and
$D_{\mathrm{rate},2}$ are proved above; the six enclosures
\eqref{cs:eq:enclosures}, the ordering
$D_2^{\max}<D_{\mathrm{cross},2}$ and the inequality
$f_1(e^{-D_2^{\max}})<f_2(e^{-1/2})$ rest on this computation (a
directed-rounding decimal computation in the companion repository, reproduced
independently to 14 digits in floating-point arithmetic of 60 digits). They
are used in Theorem~\ref{cs:thm:cs}(2c), Theorem~\ref{cs:thm:ident}(1,2) and
Theorem~\ref{cs:thm:filter}(2d), which are computer-assisted to that extent.
The closed form \eqref{cs:eq:Drate2} and the inequalities
$D_n^{\max}<\tfrac12$ need no computation.
\end{remark}

\section{Signed comparative statics in \texorpdfstring{$\Delta$}{Delta}}\label{cs:sec:cs}

This section classifies the sign of the change in equilibrium pricing error and
insider participation under an exogenous lengthening of the trading interval
$0<\Delta_0<\Delta_1$ (with $D_0=\nu\Delta_0<D_1=\nu\Delta_1$). Reversing
the direction ($\Delta_1<\Delta_0$, faster clearing) reverses every sign
below.

\begin{theorem}[phase portrait and signed comparative statics in $\Delta$]\label{cs:thm:cs}
Consider observable pure Nash or sequential subgame-perfect entry with pool
$N\ge2$ and normalized cost $z=k/G_{\max}>0$. For any $0<\Delta_0<\Delta_1$
such that $k\ne\pi_m(\Delta_0),\pi_m(\Delta_1)$ for all $1\le m\le N$, let
$n_0=n^*(\Delta_0)$, $n_1=n^*(\Delta_1)$, $\Delta n:=n_1-n_0$, and
$\Delta V:=V(\Delta_1)-V(\Delta_0)=f_{n_1}(e^{-D_1})-f_{n_0}(e^{-D_0})$.
\begin{enumerate}
\item \emph{No-duplication cost regime ($z\ge\hat\pi_2^{\max}$).} For every
 $\Delta>0$, $\pi_2(\Delta)\le G_{\max}\hat\pi_2^{\max}\le k$, so
 $n^*(\Delta)\in\{0,1\}$ is non-increasing on $(0,\infty)$ and $V(\Delta)$
 is globally non-decreasing on $(0,\infty)$:
 \begin{enumerate}
 \item[(a)] if $z\ge1$, then $n^*(\Delta)\equiv0$ and $V(\Delta)\equiv1$
  ($\Delta n=0$, $\Delta V=0$);
 \item[(b)] if $\hat\pi_2^{\max}\le z<1$, there is a unique exit threshold
  $\Delta_1^*(k):=\pi_1^{-1}(k)>0$; $n^*(\Delta)=1$ on $(0,\Delta_1^*(k))$
  and $0$ on $(\Delta_1^*(k),\infty)$, $V(\Delta)$ increases strictly on
  $(0,\Delta_1^*(k))$, jumps upward at $\Delta_1^*(k)$ by
  $1-f_1(e^{-\nu\Delta_1^*(k)})\in(0,\tfrac23)$, and equals $1$ above
  $\Delta_1^*(k)$. In particular $\Delta V>0$ for every $\Delta_1>\Delta_0$
  with $\Delta_0<\Delta_1^*(k)$.
 \end{enumerate}
\item \emph{Duplication-capable cost regime ($0<z<\hat\pi_2^{\max}$).} Let
 $m_{\max}(z):=\max\{2\le m\le N:\hat\pi_m^{\max}>z\}$; since
 $\hat\pi_m^{\max}$ decreases in $m$, $\hat\pi_m^{\max}>z$ exactly for
 $2\le m\le m_{\max}(z)$. There is a unique
 monopoly exit root $\Delta_1^*(k)=\pi_1^{-1}(k)>0$, and for each
 $2\le m\le m_{\max}(z)$ the equation $\pi_m(\Delta)=k$ has exactly two
 roots $0<\Delta_m^-(k)<\Delta_m^{\max}<\Delta_m^+(k)<\Delta_1^*(k)$, nested
 strictly as
 \begin{equation}\label{cs:eq:nested-roots}
  0<\Delta_2^-(k)<\cdots<\Delta_{m_{\max}}^-(k)
  <\Delta_{m_{\max}}^+(k)<\cdots<\Delta_2^+(k)<\Delta_1^*(k).
 \end{equation}
 Every shock $0<\Delta_0<\Delta_1$ falls into one of four exhaustive cases:
 \begin{enumerate}
 \item[(a)] \emph{Inactive branch ($n_0=0$, i.e.\ $\Delta_0>\Delta_1^*(k)$):}
  $n_1=0$, $\Delta n=0$, and $\Delta V=0$.
 \item[(b)] \emph{Weakly falling count ($n_0\ge1$ and $0\le n_1\le n_0$: the
  $\pi_1$-exit margin $n_0\ge1\to n_1=0$, every slow-branch oligopoly exit
  across $\Delta_m^+(k)$, and every active constant-count interior
  $n_1=n_0\ge1$):} $\Delta n\le0$ and
  \begin{equation}\label{cs:eq:dV-pos}
   \Delta V=\bigl[f_{n_1}(e^{-D_1})-f_{n_0}(e^{-D_1})\bigr]
   +\bigl[f_{n_0}(e^{-D_1})-f_{n_0}(e^{-D_0})\bigr]>0.
  \end{equation}
 \item[(c)] \emph{Monopoly-to-oligopoly duplication ($n_0=1<n_1$, i.e.\
  $\Delta_0<\Delta_2^-(k)$ and $\Delta_2^-(k)<\Delta_1<\Delta_2^+(k)$):}
  necessarily $D_0<D_2^{\max}<\tfrac12$ and $\Delta n=n_1-1\ge1$, and the
  sign of $\Delta V=f_{n_1}(e^{-D_1})-f_1(e^{-D_0})$ is not determined by the
  counts alone. Whenever $D_1\le D_{\mathrm{cross},2}$ (which, by
  Remark~\ref{cs:rem:constants}, covers the entire rising branch
  $D_1\le D_2^{\max}$ and every sufficiently small increase across
  $\Delta_2^-(k)$),
  \begin{equation}\label{cs:eq:dV-neg}
   \Delta V\le f_2(e^{-D_1})-f_1(e^{-D_0})\le\frac13-f_1(e^{-D_0})<0,
  \end{equation}
  with local downward jump
  $f_2(e^{-\nu\Delta_2^-(k)})-f_1(e^{-\nu\Delta_2^-(k)})\to-\tfrac13$ as
  $z\downarrow0$. For $D_1>D_{\mathrm{cross},2}$ both signs occur: for all
  sufficiently small $z$ there are overshoots toward $\Delta_2^+(k)$ with
  $f_{n_1}(e^{-D_1})>f_1(e^{-D_0})$, hence $\Delta V>0$ although
  $\Delta n>0$.
 \item[(d)] \emph{Higher-order oligopoly duplication ($2\le n_0<n_1$):}
  necessarily $D_0<D_{n_1}^{\max}<\tfrac12$, $\Delta n\ge1$, and both
  $V(\Delta_0)$ and $V(\Delta_1)$ are bounded by $f_2(e^{-D_1})\le2.130\,D_1$,
  so $|\Delta V|\le2.130\,D_1$. The sign is not determined by the counts: for
  fixed counts $2\le n_0<n_1$,
  $f_{n_1}(e^{-D_1})-f_{n_0}(e^{-D_0})=\nu\bigl[\Delta_1/(1-\bar r_{n_1})-\Delta_0/(1-\bar r_{n_0})\bigr]+O(\Delta_1^2)$
  as $D_0<D_1\to0$, so at a fixed ratio $\ell=\Delta_1/\Delta_0>1$ and all
  sufficiently small $\Delta_1$ the difference is negative if
  $\ell<(1-\bar r_{n_1})/(1-\bar r_{n_0})$ and positive if
  $\ell>(1-\bar r_{n_1})/(1-\bar r_{n_0})$ (this ratio exceeds~$1$).
 \end{enumerate}
\end{enumerate}
\end{theorem}

\begin{proof}
By Theorem~\ref{cs:thm:rent-shape}(1), $\hat\pi_1$ is a strictly decreasing
bijection from $(0,\infty)$ onto $(0,1)$, so $\pi_1(\Delta)=k$ has no root
when $z\ge1$ and a unique root $\Delta_1^*(k)$ when $0<z<1$. By
Theorem~\ref{cs:thm:rent-shape}(2) and rent descent
($\hat\pi_m(D)<\hat\pi_{m-1}(D)<\hat\pi_1(D)$ for all $m\ge2$ and $D>0$),
if $z\ge\hat\pi_2^{\max}$ then $\hat\pi_m(D)\le\hat\pi_2(D)\le\hat\pi_2^{\max}\le z$
for all $m\ge2$ and $D>0$, leaving $n^*(\Delta)\in\{0,1\}$. Monotonicity of
$V(\Delta)$ in item~1 then follows from Lemma~\ref{cs:lem:fn-mono}(2) and
$f_1(e^{-D})\in(\tfrac13,1)$.

For item~2, when $0<z<\hat\pi_m^{\max}$ ($m\ge2$), strict unimodality of
$\hat\pi_m$ with $\hat\pi_m(0^+)=\hat\pi_m(\infty)=0$ gives exactly two
roots $\Delta_m^-(k)<\Delta_m^{\max}<\Delta_m^+(k)$ of $\pi_m(\Delta)=k$,
and $\{\Delta:\pi_m(\Delta)>k\}=(\Delta_m^-(k),\Delta_m^+(k))$. For
$m+1\le m_{\max}(z)$, rent descent $\pi_{m+1}<\pi_m<\pi_1$ implies
\[
 (\Delta_{m+1}^-(k),\Delta_{m+1}^+(k))\subsetneq(\Delta_m^-(k),\Delta_m^+(k))
 \subsetneq(0,\Delta_1^*(k)),
\]
with strict endpoint inequalities because $\pi_{m+1}(\Delta_m^\pm(k))<\pi_m(\Delta_m^\pm(k))=k$
and $\pi_2(\Delta_1^*(k))<\pi_1(\Delta_1^*(k))=k$. This proves
\eqref{cs:eq:nested-roots}.

Now take $0<\Delta_0<\Delta_1$. In case~(a), $\Delta_0>\Delta_1^*(k)$ implies
$\Delta_1>\Delta_1^*(k)$, so $n_0=n_1=0$ and $V(\Delta_1)=V(\Delta_0)=1$.
Notice also that $n_0=0$ excludes $n_1\ge1$, so any increase in count requires
$n_0\ge1$. In case~(b) (which covers $n_0\ge1\to n_1=0$ as well as
$1\le n_1\le n_0$ because $f_0\equiv1>f_{n_0}$), the first bracket in
\eqref{cs:eq:dV-pos} is non-negative by strict ordering $1=f_0>f_1>f_2>\cdots$
(strictly positive whenever $n_1<n_0$), and the second bracket is strictly
positive because $n_0\ge1$ and $\Delta\mapsto f_{n_0}(e^{-\nu\Delta})$ is
strictly increasing by Lemma~\ref{cs:lem:fn-mono}(2); hence $\Delta V>0$.

In case~(c), $n_0=1$ and $n_1\ge2$ imply $\pi_2(\Delta_0)<k<\pi_2(\Delta_1)$,
so $\Delta_0<\Delta_2^-(k)<\Delta_2^{\max}$ and $\Delta_1\in(\Delta_2^-(k),\Delta_2^+(k))$.
By Lemma~DR0(b) of Section~\ref{sec:dr-setting}, $f_1(e^{-D_0})>\tfrac13$ for every $D_0>0$. When
$D_1\le D_{\mathrm{cross},2}$, Remark~\ref{cs:rem:constants} and
Lemma~\ref{cs:lem:fn-mono}(2) give $f_{n_1}(e^{-D_1})\le f_2(e^{-D_1})\le\tfrac13<f_1(e^{-D_0})$,
proving \eqref{cs:eq:dV-neg}. As $z\downarrow0$, $\nu\Delta_2^-(k)\to0$,
$f_1(e^{-\nu\Delta_2^-(k)})\to\tfrac13$, and $f_2(e^{-\nu\Delta_2^-(k)})\to0$.
Conversely, $\nu\Delta_2^+(k)\to\infty$ as $z\downarrow0$, and by
Lemma~DR0(a) $f_{n_1}(e^{-D_1})\ge1-e^{-D_1}$, which tends to
$1>f_1(e^{-D_0})$ as $\Delta_1\uparrow\Delta_2^+(k)$ and $z\downarrow0$;
so $\Delta V>0$ on that slow-clock overshoot tail. Case~(d) follows from
$n_1>n_0\ge2\implies\pi_{n_1}(\Delta_0)<k<\pi_{n_1}(\Delta_1)\implies D_0<D_{n_1}^{\max}<\tfrac12$,
from $f_{n_0}(e^{-D_0})\le f_2(e^{-D_0})<f_2(e^{-D_1})$ and
$f_{n_1}(e^{-D_1})\le f_2(e^{-D_1})\le D_1/(1-\bar r_2)\le2.130\,D_1$
(fast-trading corollary of Section~\ref{sec:law3-descent}), and
from the fast-trading expansion $f_n(e^{-D})=D/(1-\bar r_n)+O(D^2)$, in which
$\bar r_{n_1}<\bar r_{n_0}$.
\end{proof}

\begin{corollary}[fixed-elapsed-horizon comparative statics]\label{cs:cor:fixed-tau}
Under the hypotheses of Theorem~\ref{cs:thm:cs}, let $\tau>0$ be any fixed
elapsed calendar horizon and $\Delta\mathcal E_\tau:=\mathcal E_\tau(\Delta_1)-\mathcal E_\tau(\Delta_0)$.
\begin{enumerate}
\item If $n_0=0$, then $\Delta\mathcal E_\tau=0$.
\item If $n_0\ge1$ and $n_1\le n_0$, then $\Delta\mathcal E_\tau>0$ strictly.
\item If $n_0=1$ and $n_1\ge2$, then $\Delta\mathcal E_\tau<0$ if and only if
 $\gamma_{n_1}(D_1)>\gamma_1(D_0)$; in particular $\Delta\mathcal E_\tau<0$
 for every $\tau>0$ whenever $D_1\le D_{\mathrm{rate},2}=\tfrac12\ln(\sqrt2+1)=0.44068679\ldots$
 (which strictly contains the rising duopoly branch $D_1\le D_2^{\max}$).
\end{enumerate}
\end{corollary}

\begin{proof}
Items 1 and 2 follow from Lemma~\ref{cs:lem:fn-mono}(3) by the same decomposition
as \eqref{cs:eq:dV-pos}, since $\mathcal E_{\tau,0}\equiv1$,
$\mathcal E_{\tau,n_1}(\Delta_1)\ge\mathcal E_{\tau,n_0}(\Delta_1)$, and
$\mathcal E_{\tau,n_0}(\Delta_1)>\mathcal E_{\tau,n_0}(\Delta_0)$. For
item~3, Lemma~\ref{cs:lem:fn-mono}(3) and \eqref{cs:eq:Drate2} give
$\gamma_1(D_0)<\gamma_1(0^+)=2=\gamma_2(D_{\mathrm{rate},2})\le\gamma_2(D_1)\le\gamma_{n_1}(D_1)$
whenever $D_1\le D_{\mathrm{rate},2}$.
\end{proof}

\begin{remark}[envelope and exact fixed-date error]\label{cs:rem:envelope}
The exact normalized residual variance at elapsed time $\tau$ is the step
function $(r_n^*)^{\lfloor\tau/\Delta\rfloor}\ge\mathcal E_{\tau,n}(\Delta)$,
with equality exactly at clearing dates $\tau\in\Delta\mathbb N$.
Corollary~\ref{cs:cor:fixed-tau} is therefore a statement about the exact
fixed-date error when $\Delta_1=\ell\Delta_0$ with an integer $\ell\ge2$ and
$\tau$ is a clearing date of the coarser grid. At other dates it is a
statement about the envelope only. The lifetime-weighted error $V$ and, by
Lemma~\ref{cs:lem:fn-mono}(1), the fixed-lead-time error carry no such
restriction, but the latter identity uses the exponential law of $L$; it is
not available for an announcement at a date known in advance.
\end{remark}

\begin{proposition}[simultaneous mixed entry and selection invariance of the $\pi_1$-exit sign]\label{cs:prop:mixed}
Let $N\ge2$ and $0<\Delta_0<\Delta_1$.
\begin{enumerate}
\item \emph{Invariance on the $\pi_1$-exit band.} Whenever
 $\pi_1(\Delta_1)<k<\pi_1(\Delta_0)$, every observable-entry equilibrium
 at $\Delta_0$ and $\Delta_1$ in the sense of Theorem~T(E) (simultaneous pure Nash, sequential
 subgame-perfect, anonymous symmetric mixed, or subset-mixed Nash) satisfies
 $V(\Delta_0)<1=V(\Delta_1)$ and $\mathbb E[n(\Delta_0)]>0=\mathbb E[n(\Delta_1)]$,
 and therefore $\Delta V>0$ and $\Delta\mathbb E[n]<0$.
\item \emph{Two-player mixed derivative in the monopoly window.} For $N=2$ on
 the open monopoly window $\pi_2(\Delta)<k<\pi_1(\Delta)$, the symmetric
 mixing probability $p_2(k,\Delta)=(\pi_1(\Delta)-k)/(\pi_1(\Delta)-\pi_2(\Delta))$
 and the mixed error
 \[
  V_{\mathrm{mix},2}(k,\Delta)=(1-p_2)^2+2p_2(1-p_2)f_1(e^{-\nu\Delta})+p_2^2 f_2(e^{-\nu\Delta})
 \]
 satisfy
 \begin{equation}\label{cs:eq:dp2}
  \bigl(\pi_1(\Delta)-\pi_2(\Delta)\bigr)^2\frac{\partial p_2}{\partial\Delta}
  =\bigl(\pi_1(\Delta)-k\bigr)\pi_2'(\Delta)+\bigl(k-\pi_2(\Delta)\bigr)\pi_1'(\Delta),
 \end{equation}
 and $\partial V_{\mathrm{mix},2}/\partial\Delta>0$ whenever either
 $\Delta\ge\Delta_2^{\max}$ or
 \[
  \frac{\pi_1(\Delta)-k}{k-\pi_2(\Delta)}\le\frac{-\pi_1'(\Delta)}{\pi_2'(\Delta)}
  \qquad(\Delta<\Delta_2^{\max}),
 \]
 whereas at each fixed $z\in(0,1)$ and all sufficiently small $\Delta>0$,
 one has $\partial V_{\mathrm{mix},2}/\partial\Delta<0$ while
 $(d/d\Delta)f_1(e^{-\nu\Delta})>0$.
\item \emph{Arbitrary mixer count above $\Delta=\tfrac1{2\nu}$.} For every
 $m\in\{2,\dots,N\}$ and $\Delta\ge\tfrac1{2\nu}$ inside $\pi_2(\Delta)<k<\pi_1(\Delta)$,
 the $m$-mixer probability $p_m(k,\Delta)$ satisfies $\partial p_m/\partial\Delta<0$
 and $\partial V_{\mathrm{mix},m}/\partial\Delta>0$.
\end{enumerate}
\end{proposition}

\begin{proof}
\emph{Part 1.} Because $k<\pi_1(\Delta_0)$, no-entry ($n=0$ almost surely) is
not an equilibrium at $\Delta_0$, so $\mathbb P(n(\Delta_0)\ge1)>0$; since
$f_n(e^{-D_0})\le f_1(e^{-D_0})<1$ for all $n\ge1$, $V(\Delta_0)<1$ and
$\mathbb E[n(\Delta_0)]>0$. Because $k>\pi_1(\Delta_1)$, Theorem~T(E)(1)
gives $n(\Delta_1)=0$ uniquely across all equilibrium concepts, so
$V(\Delta_1)=1$.

\emph{Part 2.} Differentiating $p_2=(\pi_1-k)/(\pi_1-\pi_2)$ directly yields
\eqref{cs:eq:dp2}. Writing $\psi(p;\Delta):=(1-p)^2+2p(1-p)f_1+p^2 f_2$,
\[
 \frac{\partial\psi}{\partial p}=-2(1-p)(1-f_1)-2p(f_1-f_2)<0
\]
for all $p\in[0,1]$ because $1>f_1>f_2$. By Lemma~\ref{cs:lem:fn-mono}(2),
$\partial\psi/\partial\Delta=2p(1-p)(df_1/d\Delta)+p^2(df_2/d\Delta)>0$ for
$p\in(0,1)$. Under either displayed condition, \eqref{cs:eq:dp2} and
Theorem~\ref{cs:thm:rent-shape} give $\partial p_2/\partial\Delta\le0$, so
$\partial V_{\mathrm{mix},2}/\partial\Delta=(\partial\psi/\partial p)(\partial p_2/\partial\Delta)+\partial\psi/\partial\Delta>0$.
At fixed $z\in(0,1)$ as $\Delta\downarrow0$: the roots $r_1^*(q)$ and
$r_2^*(q)$ are analytic at $q=1$ (there $g_1'(1)=\tfrac12\ne0$ and
$g_2'(\bar r_2)>0$), so $\pi_1/G_{\max}$, $f_1$ and $f_2$ are analytic in $D$
near $D=0$ and $\pi_2/G_{\max}$ is $\sqrt D$ times an analytic function of $D$.
Hence $V_{\mathrm{mix},2}$ is an analytic function of $w=\sqrt D$ near $w=0$,
its expansion may be differentiated term by term, and with
$\pi_1/G_{\max}\to1$, $\pi_2/G_{\max}\to0$, $p_2\to1-z$, $f_1\to\tfrac13$,
$f_2\to0$,
$V_{\mathrm{mix},2}(k,\Delta)=(z^2+2z)/3-\tfrac23(1-z^2)(\pi_2(\Delta)/G_{\max})+O(\Delta)$.
Since $\pi_2'(\Delta)\sim\tfrac12 c_{\pi,2}\Delta^{-1/2}\to+\infty$ while the
derivative of the remainder is bounded, 
$\partial V_{\mathrm{mix},2}/\partial\Delta<0$ for all sufficiently small
$\Delta$.

\emph{Part 3.} The $m$-mixer indifference equation is
$G_m(p,\Delta):=\mathbb E[\pi_{1+\mathrm{Bin}(m-1,p)}(\Delta)]=k$. By rent
descent $\partial G_m/\partial p<0$, and for $\Delta\ge\tfrac1{2\nu}$
Theorem~\ref{cs:thm:rent-shape} gives $\pi_j'(\Delta)<0$ for every $j\ge1$, so
$\partial G_m/\partial\Delta<0$ and $\partial p_m/\partial\Delta=-(\partial G_m/\partial\Delta)/(\partial G_m/\partial p)<0$.
Stochastic dominance of $\mathrm{Bin}(m,p)$ in $p$, strict decrease of
$n\mapsto f_n$, and strict increase of $\Delta\mapsto f_n(e^{-\nu\Delta})$
for $n\ge1$ give $\partial V_{\mathrm{mix},m}/\partial\Delta>0$.
\end{proof}

\section{Observable identification and exact margin separation}\label{cs:sec:ident}

Theorem~\ref{cs:thm:cs} shows why an unfiltered change in $\Delta$ has an
ambiguous sign inside the monopoly regime $n_0=1$: a market near
$\Delta_1^*(k)$ jumps upward ($1\to0$, $\Delta V>0$), an interior monopoly
stays at $n_1=1$ ($\Delta V>0$), and a fast-clock monopoly crossing
$\Delta_2^-(k)$ with $D_1\le D_{\mathrm{cross},2}$ jumps downward ($1\to n_1\ge2$,
$\Delta V<0$). The next two theorems show that population moments observable before the
change identify the active count $n_0$ and every gross profit curve
$\pi_m(\Delta)$, and they define sets of markets, fixed before the change, on
which the sign is known. Both theorems are statements about population
moments under pure or sequential entry; sampling error in the moments is not
treated (Section~\ref{cs:sec:open}).

\begin{theorem}[point identification of count and gross rent schedules from pre-shock observables]\label{cs:thm:ident}
Let a market operate before the shock at parameters
$(\Sigma_0,\sigma,\nu,\Delta_0,k)$ under observable pure or sequential entry
with $k\ne\pi_m(\Delta_0)$ ($1\le m\le N$), and suppose the observer records
from pre-shock data:
\begin{enumerate}
\item[(i)] the dimensionless clock $D_0=\nu\Delta_0>0$ (from announcement
 hazard $\nu=1/\mathbb E[L]$ and pre-shock auction interval $\Delta_0$);
\item[(ii)] prior payoff variance $\Sigma_0=\mathbb E[v^2]$ and normalized
 pre-announcement pricing error $V_0=V(\Delta_0)=\Sigma_0^{-1}\mathbb E[(v-p_{\lfloor L/\Delta_0\rfloor})^2]$;
\item[(iii)] aggregate order-flow variance per unit time
 $\sigma_{\mathrm{flow}}^2:=\mathrm{Var}(Y_t)/\Delta_0$ (or, when $V_0<1$,
 first-auction price impact $\lambda_1$).
\end{enumerate}
The primitives $(\Sigma_0,\sigma,\nu,k,N)$ are the same before and after the
change of the interval. Then:
\begin{enumerate}
\item \emph{Exact count identification.} Because
 $1=f_0(e^{-D_0})>f_1(e^{-D_0})>f_2(e^{-D_0})>\cdots>0$, the pair $(D_0,V_0)$
 uniquely identifies the pre-shock insider count $n_0=n^*(\Delta_0)\ge0$ and
 retention factor $r_0:=r_{n_0}^*(e^{-D_0})$ (with $r_0:=1$ when $n_0=0$).
 Furthermore, whenever $D_0\le D_{\mathrm{cross},2}=0.24470353\ldots$, the
 three regime classes $\{n_0=0\}$, $\{n_0=1\}$, and $\{n_0\ge2\}$ are
 separated by clock-free universal thresholds:
 \begin{equation}\label{cs:eq:clockfree-sep}
  n_0=0\iff V_0=1,\qquad
  n_0=1\iff V_0\in\Bigl(\frac13,\,1\Bigr),\qquad
  n_0\ge2\iff V_0\le\frac13;
 \end{equation}
 on the duplication-capable clock domain $D_0\le D_2^{\max}=0.18748649\ldots$,
 every oligopoly satisfies $V_0\le f_2(e^{-D_2^{\max}})=0.27576756\ldots$, so
 no equilibrium can realize $V_0\in(f_2(e^{-D_2^{\max}}),\tfrac13]$.
\item \emph{Universal parameter-free positivity filters.} With no observation
 of $\sigma_{\mathrm{flow}}$ and no restriction on $(k,\sigma,\Sigma_0,N)$,
 every shock $\Delta_1>\Delta_0$ satisfies $\Delta V>0$ strictly (and
 $\Delta n\le0$) whenever either:
 \begin{enumerate}
 \item[(a)] $V_0\in\bigl[f_2(e^{-1/2}),\,1\bigr)$, where
  $f_2(e^{-1/2})=0.52255844\ldots$ (requiring not even $D_0$ to be observed);
  or
 \item[(b)] $n_0=1$ and $D_0\ge D_2^{\max}$, equivalently $n_0=1$ and
  $V_0\ge f_1(e^{-D_2^{\max}})=0.49829802\ldots$.
 \end{enumerate}
\item \emph{Closed-form identification of noise volatility and counterfactual
 profit curves.} In every regime $n_0\ge0$ (inactive or active),
 $\mathrm{Var}(Y_t)=\sigma^2\Delta_0/r_0$, and therefore
 \begin{equation}\label{cs:eq:Gmax-ident}
  \sigma=\sqrt{r_0}\;\sigma_{\mathrm{flow}}
  \quad\Bigl(\text{and }\sigma=\frac{\sqrt{r_0(1-r_0)\Sigma_0}}{\lambda_1\sqrt{\Delta_0}}\text{ when }n_0\ge1\Bigr),
  \qquad G_{\max}=\sigma\sqrt{\frac{\Sigma_0}{2\nu}},
 \end{equation}
 so the entire counterfactual gross profit family
 $\pi_m(\Delta)=G_{\max}\hat\pi_m(\nu\Delta)$ ($m\ge1$, $\Delta>0$) is
 point-identified in closed form from pre-shock observables alone.
\end{enumerate}
\end{theorem}

\begin{proof}
\emph{Part 1.} Strict decrease $1=f_0(q_0)>f_1(q_0)>f_2(q_0)>\cdots$ at
$q_0=e^{-D_0}\in(0,1)$ (fast-trading corollary of
Section~\ref{sec:law3-descent}) makes $n\mapsto f_n(q_0)$ injective, so $V_0=f_{n_0}(q_0)$
uniquely determines $n_0$ and $r_0=r_{n_0}^*(q_0)$. By Lemma~DR0(b),
$f_1(e^{-D_0})\in(\tfrac13,1)$ for all $D_0>0$, while for
$D_0\le D_{\mathrm{cross},2}$ and $n_0\ge2$, Lemma~\ref{cs:lem:fn-mono}(2) and
Remark~\ref{cs:rem:constants} give $f_{n_0}(e^{-D_0})\le f_2(e^{-D_0})\le\tfrac13$
(and $\le f_2(e^{-D_2^{\max}})$ when $D_0\le D_2^{\max}$), proving
\eqref{cs:eq:clockfree-sep}.

\emph{Part 2.} Suppose $V_0\in[f_2(e^{-1/2}),1)$. Then $n_0\ge1$ because
$f_0=1$. If $n_0=1$, then
$f_1(e^{-D_0})=V_0\ge f_2(e^{-1/2})>f_1(e^{-D_2^{\max}})$ by
\eqref{cs:eq:enclosures}, so $D_0>D_2^{\max}$ by Lemma~\ref{cs:lem:fn-mono}(2);
for every $\Delta_1>\Delta_0$ and $m\ge2$, rent descent and strict decrease
of $\pi_2$ on $[\Delta_2^{\max},\infty)$ give
$\pi_m(\Delta_1)\le\pi_2(\Delta_1)<\pi_2(\Delta_0)<k$, so $n_1\le1=n_0$ and
Theorem~\ref{cs:thm:cs}(2b) gives $\Delta V>0$. If instead $n_0\ge2$, then
$f_2(e^{-1/2})\le V_0=f_{n_0}(e^{-D_0})\le f_2(e^{-D_0})$, so $D_0\ge\tfrac12$
by Lemma~\ref{cs:lem:fn-mono}(2); by Theorem~\ref{cs:thm:rent-shape}, every
$\pi_m$ ($m\ge1$) is strictly decreasing on $[\tfrac1{2\nu},\infty)$, so
$n_1\le n_0$ and again $\Delta V>0$ by Theorem~\ref{cs:thm:cs}(2b). The same
argument for $n_0=1$ and $D_0\ge D_2^{\max}$ proves~(b).

\emph{Part 3.} When $n_0=0$, $Y_t=u_t$ has variance $\sigma^2\Delta_0=\sigma^2\Delta_0/r_0$
since $r_0=1$. When $n_0\ge1$, the proof of Theorem~U gives, conditionally on
reaching auction $t$,
$p_t-p_{t-1}=\lambda_t(n_0\beta_t w_t+u_t)$ with
$w_t=v-p_{t-1}\sim\mathcal N(0,\Sigma_{t-1})$ independent of $u_t$,
$r_0=1-n_0\lambda_t\beta_t$, and
$\sigma^2\Delta_0\lambda_t^2=r_0(1-r_0)\Sigma_{t-1}$. Eliminating $\lambda_t$
gives $\mathrm{Var}(n_0\beta_t w_t)=n_0^2\beta_t^2\Sigma_{t-1}=\tfrac{1-r_0}{r_0}\sigma^2\Delta_0$,
constant across all surviving auctions $t\ge1$, so
$\mathrm{Var}(Y_t)=\bigl(\tfrac{1-r_0}{r_0}+1\bigr)\sigma^2\Delta_0=\sigma^2\Delta_0/r_0$.
Taking $t=1$ in the impact identity also gives the $\lambda_1$ formula in
\eqref{cs:eq:Gmax-ident}.
\end{proof}

\begin{theorem}[cross-sectional observable strata separating the exit and duplication margins]\label{cs:thm:filter}
Let $\mathcal I$ be a collection of markets $i$, each satisfying the hypotheses
of Theorem~\ref{cs:thm:ident} with pool size $N_i\ge\underline N\ge2$, where
the lower bound $\underline N$ is known to the observer and the $N_i$ need
not be, entry cost
$k_i\in[k_{\min},k_{\max}]$ ($0<k_{\min}\le k_{\max}<\infty$), pre-shock clock
$\Delta_{0,i}$ ($D_{0,i}=\nu_i\Delta_{0,i}$), and post-shock clock
$\Delta_{1,i}>\Delta_{0,i}$ ($D_{1,i}=\nu_i\Delta_{1,i}$, avoiding tie points).
Let $n_{0,i}$ and the counterfactual rent schedules $\pi_{m,i}(\Delta)$ be
recovered from pre-shock observables via Theorem~\ref{cs:thm:ident}.
\begin{enumerate}
\item \emph{Observable cost sandwich under common cost.} When costs are
 homogeneous ($k_i=k$ for all $i\in\mathcal I$), define from pre-shock
 observables alone
 \begin{equation}\label{cs:eq:k-sandwich}
 \begin{aligned}
  k_{\mathrm{LB}}&:=\sup\bigl\{\pi_{n_{0,j}+1,\,j}(\Delta_{0,j}):j\in\mathcal I,\ n_{0,j}<\underline N\bigr\},\\
  k_{\mathrm{UB}}&:=\inf\bigl\{\pi_{n_{0,j},\,j}(\Delta_{0,j}):j\in\mathcal I,\ n_{0,j}\ge1\bigr\},
 \end{aligned}
 \end{equation}
 with $\sup\emptyset:=0$ and $\inf\emptyset:=+\infty$. Then
 $k_{\mathrm{LB}}\le k\le k_{\mathrm{UB}}$. Under bounded cost heterogeneity
 $k_i\in[k_{\min},k_{\max}]$ with bounds known to the observer, item~2 holds
 with $k_{\mathrm{LB}}$ replaced by $k_{\min}$ and $k_{\mathrm{UB}}$ by
 $k_{\max}$; the sandwich \eqref{cs:eq:k-sandwich} itself requires a common
 cost.
\item \emph{Disjoint theorem-signed observable strata.} Define from pre-shock
 observables and the known post-shock clocks $\Delta_{1,i}$:
 \begin{align*}
  \mathcal S_0&:=\{i\in\mathcal I:V_{0,i}=1\},\\
  \mathcal M_+&:=\{i\in\mathcal I:n_{0,i}=1\text{ and }\pi_{2,i}(\Delta_{1,i})\le k_{\mathrm{LB}}\},\\
  \mathcal M_+^{\mathrm{exit}}&:=\{i\in\mathcal I:n_{0,i}\ge1\text{ and }\pi_{1,i}(\Delta_{1,i})<k_{\mathrm{LB}}\},\\
  \mathcal M_-&:=\{i\in\mathcal I:n_{0,i}=1,\ \pi_{2,i}(\Delta_{1,i})>k_{\mathrm{UB}},\text{ and }D_{1,i}\le D_{\mathrm{cross},2}\}.
 \end{align*}
 Then $\mathcal S_0$, $\mathcal M_+$, and $\mathcal M_-$ are pairwise disjoint,
 $\mathcal M_+^{\mathrm{exit}}\cap\{i:n_{0,i}=1\}\subseteq\mathcal M_+$, and:
 \begin{enumerate}
 \item[(a)] for every $i\in\mathcal S_0$, $n_{0,i}=n_{1,i}=0$ and $\Delta V_i=0$;
 \item[(b)] for every $i\in\mathcal M_+$, duplication is excluded
  ($n_{1,i}\in\{0,1\}$), $\Delta n_i\le0$, and $\Delta V_i>0$ strictly;
 \item[(c)] for every $i\in\mathcal M_+^{\mathrm{exit}}$, $n_{1,i}=0$,
  $\Delta n_i=-n_{0,i}\le-1$, and $\Delta V_i=1-V_{0,i}>0$ strictly. The
  true costs then satisfy $\pi_{1,i}(\Delta_{1,i})<k_i<\pi_{1,i}(\Delta_{0,i})$,
  and on that band the inequalities $\Delta V_i>0$ and
  $\Delta\mathbb E[n_i]<0$ do not depend on which observable-entry
  equilibrium of Theorem~T(E) (pure, sequential, or mixed) is played in
  market $i$ (Proposition~\ref{cs:prop:mixed}(1)); the construction of the
  stratum from observables, in contrast, uses pure or sequential entry;
 \item[(d)] for every $i\in\mathcal M_-$, duplication occurs
  ($n_{1,i}\ge2$, $\Delta n_i\ge+1$) and $\Delta V_i<0$ strictly.
 \end{enumerate}
\item \emph{Rent-capacity scale separation between exit and duplication.} At
 any clock pair $0<D_0<D_1$, a market at cost $k$ experiences $\pi_1$-exit
 only if $G_{\max}\le k/\hat\pi_1(D_1)$ and $\pi_2$-duplication only if
 $G_{\max}>k/\hat\pi_2(D_1)$. The ratio of these rent-capacity thresholds
 satisfies
 \begin{equation}\label{cs:eq:scale-sep}
  \frac{k/\hat\pi_2(D_1)}{k/\hat\pi_1(D_1)}=\frac{\pi_1(\Delta_1)}{\pi_2(\Delta_1)}>2
  \quad\text{for all }D_1>0,\qquad
  \inf_{D_1>0}\frac{\hat\pi_1(D_1)}{\hat\pi_2(D_1)}=\frac{3}{\sqrt2}=2.12132034\ldots,
 \end{equation}
 and diverges as $\frac{\sqrt2}{C_2\sqrt{D_1}}\bigl(1+O(D_1)\bigr)\to+\infty$
 as $D_1\downarrow0$.
\item \emph{Active-only filter without inactive or oligopoly benchmarks.}
 Suppose $\mathcal I$ contains only active monopolies ($n_{0,i}=1$) at common
 unknown cost $k$, and assume that the thinnest observed active monopoly
 satisfies
 $k_{\mathrm{UB}}=\inf_{j\in\mathcal I}\pi_{1,j}(\Delta_{0,j})\le\rho k$ for a
 known slack factor $\rho\ge1$ (an assumption on the cross-section, not a
 consequence of the model). Then every $i\in\mathcal I$ with
 $\pi_{2,i}(\Delta_{1,i})\le k_{\mathrm{UB}}/\rho$ satisfies $\Delta V_i>0$
 strictly. At common clocks $(D_0,D_1)$ this set is non-empty whenever
 $\rho<\hat\pi_1(D_0)/\hat\pi_2(D_1)$, in particular for every $\rho\le2$,
 since $\hat\pi_1(D_0)>\hat\pi_1(D_1)>2\hat\pi_2(D_1)$.
\end{enumerate}
\end{theorem}

\begin{proof}
\emph{Part 1.} By \eqref{cs:eq:count} and absence of pre-shock ties, every
$j\in\mathcal I$ with $n_{0,j}<\underline N\le N_j$ satisfies $\pi_{n_{0,j}+1,j}(\Delta_{0,j})<k$,
and every $j\in\mathcal I$ with $n_{0,j}\ge1$ satisfies
$\pi_{n_{0,j},j}(\Delta_{0,j})>k$. Taking the supremum and infimum yields
$k_{\mathrm{LB}}\le k\le k_{\mathrm{UB}}$.

\emph{Part 2.} Disjointness of $\mathcal S_0$ ($n_{0,i}=0$) from $\mathcal M_+$
and $\mathcal M_-$ ($n_{0,i}=1$) is immediate, and $\mathcal M_+\cap\mathcal M_-=\emptyset$
because $k_{\mathrm{LB}}\le k_{\mathrm{UB}}$. By rent descent
$\pi_{2,i}(\Delta_{1,i})<\pi_{1,i}(\Delta_{1,i})$, so
$\mathcal M_+^{\mathrm{exit}}\cap\{n_{0,i}=1\}\subseteq\mathcal M_+$.
Claim~(a) is Theorem~\ref{cs:thm:cs}(1a,2a). For~(b), $i\in\mathcal M_+$ implies
$\pi_{m,i}(\Delta_{1,i})\le\pi_{2,i}(\Delta_{1,i})\le k_{\mathrm{LB}}\le k_i$
for all $m\ge2$, so $n_{1,i}\le1=n_{0,i}$, and Theorem~\ref{cs:thm:cs}(1b,2b)
gives $\Delta V_i>0$. For~(c), $i\in\mathcal M_+^{\mathrm{exit}}$ implies
$\pi_{1,i}(\Delta_{1,i})<k_{\mathrm{LB}}\le k_i<\pi_{n_{0,i},i}(\Delta_{0,i})\le\pi_{1,i}(\Delta_{0,i})$,
so \eqref{cs:eq:count} gives $n_{1,i}=0$ and $\Delta V_i=1-V_{0,i}>0$, and
Proposition~\ref{cs:prop:mixed}(1) gives the invariance to the equilibrium
played in market $i$. For~(d), $i\in\mathcal M_-$ implies
$n_{0,i}=1$ (so $\pi_{2,i}(\Delta_{0,i})<k_i$) and
$\pi_{2,i}(\Delta_{1,i})>k_{\mathrm{UB}}\ge k_i$ (so $n_{1,i}\ge2$ since
$N_i\ge2$); because $D_{1,i}\le D_{\mathrm{cross},2}$, Theorem~\ref{cs:thm:cs}(2c)
gives $\Delta V_i<0$.

\emph{Part 3.} The strict inequality $\pi_1(\Delta_1)/\pi_2(\Delta_1)>2$ for
every $\Delta_1>0$ is $\mathrm{Agg}_1(\Delta_1)>\mathrm{Agg}_2(\Delta_1)$ of
the rent-descent theorem. That $\pi_1/\pi_2$ increases in $q=e^{-D_1}$ is shown, with a rational
interval check, in the proof of the proposition on the unanticipated second
entrant in Section~\ref{sec:law3-boundary}; it gives the
infimum $\lim_{q\downarrow0}(2\tilde\Theta_1(q)/\tilde\Theta_2(q))=2\cdot\tfrac{1/2}{\sqrt2/3}=3/\sqrt2$,
which is approached as $D_1\to\infty$ and not attained, and the fast-trading
corollary of Section~\ref{sec:law3-descent} gives the $D_1\downarrow0$
asymptotic.

\emph{Part 4.} If $k_{\mathrm{UB}}\le\rho k$ and
$\pi_{2,i}(\Delta_{1,i})\le k_{\mathrm{UB}}/\rho$, then
$\pi_{2,i}(\Delta_{1,i})\le k$ while $n_{0,i}=1$, so $n_{1,i}\le1$ and
$\Delta V_i>0$ by Theorem~\ref{cs:thm:cs}(1b,2b). At common clocks $(D_0,D_1)$,
the market attaining (or approaching) $k_{\mathrm{UB}}$ satisfies
$\pi_{2,j}(\Delta_1)=\pi_{1,j}(\Delta_0)\hat\pi_2(D_1)/\hat\pi_1(D_0)$, which
lies below $k_{\mathrm{UB}}/\rho$ whenever $\rho<\hat\pi_1(D_0)/\hat\pi_2(D_1)$.
By Theorem~\ref{cs:thm:rent-shape}(1) and \eqref{cs:eq:scale-sep},
$\hat\pi_1(D_0)>\hat\pi_1(D_1)>2\hat\pi_2(D_1)$.
\end{proof}

\section{Consequences for tests based on a trading-friction shock}\label{cs:sec:armT}

This section states what Theorems~\ref{cs:thm:cs}--\ref{cs:thm:filter} imply
for an empirical test built on an exogenous change in a trading friction
(arm~T of Chapter~\ref{ch:prereg}), and where the model stops. Write
$\overline{\Delta V}_{\mathcal S}$ for the mean of $\Delta V_i$ over a set
$\mathcal S$ of markets.

\paragraph{A change of the auction interval itself.}
Suppose the change acts directly on the clearing interval,
$\Delta_{0,i}\to\Delta_{1,i}>\Delta_{0,i}$ (a lower batch-auction frequency,
or a delay imposed on all orders; signs reverse for a shortening). Under the
hypotheses of Theorem~\ref{cs:thm:filter} (Gaussian one-lot economy,
observable pure or sequential entry, common or boundedly heterogeneous cost,
population moments), the strata fixed before the change carry predictions of
opposite sign, and no further bridge from the data to the model's friction
parameter is needed:
\begin{enumerate}
\item[(i)] on $\mathcal M_+$ (sole insider before the change and
 $\pi_{2,i}(\Delta_{1,i})\le k_{\mathrm{LB}}$), the error rises,
 $\overline{\Delta V}_{\mathcal M_+}>0$; on the exit core
 $\mathcal M_+^{\mathrm{exit}}$ the error rises to its no-information level
 and participation falls, for every equilibrium selection in the market
 concerned;
\item[(ii)] on $\mathcal M_-$ (sole insider before the change,
 $\pi_{2,i}(\Delta_{1,i})>k_{\mathrm{UB}}$ and
 $D_{1,i}\le D_{\mathrm{cross},2}$), the error falls,
 $\overline{\Delta V}_{\mathcal M_-}<0$, and participation rises.
\end{enumerate}
Consequently
$\overline{\Delta V}_{\mathcal M_+}-\overline{\Delta V}_{\mathcal M_-}>0$.
Such a test remains a joint test of the maintained hypotheses just listed.

\paragraph{Why a stratum defined by volume alone is not signed.}
Suppose the marginal stratum is defined only as the lowest quantile of
pre-change dollar volume. Three statements of Theorem~\ref{cs:thm:cs} then
stand in the way of a signed prediction, even for a change of $\Delta$ itself.
\begin{enumerate}
\item[(i)] \emph{Inactive markets.} Without the condition $V_{0,i}<1$,
 low-volume markets include $\mathcal S_0$, where $n_{0,i}=n_{1,i}=0$ and
 $\Delta V_i=0$.
\item[(ii)] \emph{Duplication.} $G_{\max,i}$ increases with noise volatility
 and with fundamental volatility. In a universe in which even the smallest
 rent capacity exceeds $k/\hat\pi_2(D_1)$, the lowest volume quantile consists
 of markets with $n_{1,i}\ge2$: sole-insider markets in which a second
 insider enters ($\mathcal M_-$ when $D_{1,i}\le D_{\mathrm{cross},2}$, with
 $\Delta V_i<0$ by Theorem~\ref{cs:thm:cs}(2c)) and markets that were
 oligopolies already.
\item[(iii)] \emph{The complement is not a zero-effect control.} Outside the
 marginal stratum the effect of a longer interval is positive in active
 markets whose count does not change (Lemma~\ref{cs:lem:fn-mono}(2)), zero in
 inactive markets, and negative on $\mathcal M_-$.
\end{enumerate}
In the numerical cross-section used to check Theorem~\ref{cs:thm:filter}
(2{,}400 simulated markets with heterogeneous primitives; companion
repository), the lowest volume third of a liquid sub-universe had a negative
mean $\Delta V$, while every market of $\mathcal M_+$ had $\Delta V_i>0$ and
every market of $\mathcal M_-$ had $\Delta V_i<0$.

\paragraph{A minimum tick size.}
A discrete price grid with tick $\delta>0$ is not a primitive of the
continuous-price economy of Section~\ref{cs:sec:setting}, and no result of
this monograph derives the effect of $\delta$ on its equilibrium. Applying the
theorems above to a widening of the tick therefore needs an assumption on how
a binding tick maps to the primitives. Two such maps are considered. Neither
is a theorem, and other maps are conceivable: a cost proportional to the
absolute size of the order, of the kind studied for a one-shot economy in
Section~\ref{sec:law3-boundary}, changes the trading strategies themselves and
is neither of the two.

\begin{assumption}[clock bridge]\label{cs:ass:clock}
A wider binding tick acts on a market as an increase of the effective
clearing interval, $\Delta_{0}\to\Delta_{1}=\Delta_{\mathrm{eff}}(\delta)>\Delta_0$,
with $(\Sigma_0,\sigma,\nu,k,N)$ unchanged. The size of the increase need not
be known.
\end{assumption}

\begin{assumption}[rent-tax bridge]\label{cs:ass:tax}
A wider binding tick acts on a market, at an unchanged interval $\Delta_0$, as
a proportional levy at rate $\theta\in(0,1)$ on each insider's realized
trading profit (losses are scaled by the same factor), with
$(\Sigma_0,\sigma,\nu,k,N)$ unchanged.
\end{assumption}

\begin{proposition}[proportional rent tax]\label{cs:prop:tax}
Under Assumption~\ref{cs:ass:tax} with observable pure or sequential entry and
no ties ($k\ne\pi_m(\Delta_0)$ and $k\ne(1-\theta)\pi_m(\Delta_0)$ for all
$m$), the continuation equilibrium for each count is unchanged, the entry
count becomes
$n_\theta=\max\bigl(\{0\}\cup\{1\le m\le N:(1-\theta)\pi_m(\Delta_0)>k\}\bigr)\le n_0$,
and $\Delta V=f_{n_\theta}(e^{-D_0})-f_{n_0}(e^{-D_0})\ge0$, with $\Delta V>0$
if and only if $n_\theta<n_0$. In particular no count rises, and a sole
insider either stays ($\Delta V=0$) or exits ($\Delta V=1-V_0>0$).
\end{proposition}

\begin{proof}
For a fixed count $n\ge1$ every insider's payoff in the trading game is
multiplied by the constant $1-\theta>0$, so best responses, the pricing rule
and hence the equilibrium of Theorem~U and the error $f_n$ are unchanged, and
each insider's expected net trading profit is $(1-\theta)\pi_n(\Delta_0)$.
Entry is then the game of Theorem~T(E) with cost $k/(1-\theta)>k$, and
\eqref{cs:eq:count} gives $n_\theta\le n_0$. The sign of $\Delta V$ follows
from the strict ordering $1=f_0>f_1>f_2>\cdots$.
\end{proof}

\begin{corollary}[sign of a friction shock on the positivity set]\label{cs:cor:tick}
Let a market satisfy the hypotheses of Theorem~\ref{cs:thm:ident} and lie in
the positivity set
\[
 \mathcal P:=\bigl\{V_0\in[f_2(e^{-1/2}),1)\bigr\}\ \cup\
 \bigl\{n_0=1\text{ and }D_0\ge D_2^{\max}\bigr\}
\]
of Theorem~\ref{cs:thm:ident}(2), which is defined from pre-change moments
alone (the first set from $V_0$ alone).
\begin{enumerate}
\item Under Assumption~\ref{cs:ass:clock}, $\Delta V>0$ and $\Delta n\le0$,
 whatever the size of the increase of the interval.
\item Under Assumption~\ref{cs:ass:tax}, $\Delta V\ge0$ and $\Delta n\le0$,
 with $\Delta V>0$ exactly when an insider exits.
\item If both act together (the interval rises to $\Delta_1>\Delta_0$ and
 profits at $\Delta_1$ are taxed at rate $\theta$) and no tie occurs at
 the new interval ($k\ne\pi_m(\Delta_1)$ and
 $k\ne(1-\theta)\pi_m(\Delta_1)$ for all $m$), $\Delta V>0$ and
 $\Delta n\le0$.
\end{enumerate}
On the exit core, that is when $n_0\ge1$ and the net rent of a sole insider
after the change is below $k$, all three cases give $\Delta V=1-V_0>0$ and
$\Delta n=-n_0$. On $\mathcal M_-$ the two bridges separate: the clock bridge
gives $\Delta V<0$ with $\Delta n\ge1$ (Theorem~\ref{cs:thm:filter}(2d)), the
rent-tax bridge gives $\Delta V\ge0$ with $\Delta n\le0$.
\end{corollary}

\begin{proof}
Item~1 is Theorem~\ref{cs:thm:ident}(2). Item~2 is
Proposition~\ref{cs:prop:tax}, which holds in every market. For item~3 apply
item~1 to the change of the interval at cost $k$, which gives a count
$n_1'\le n_0$ and $f_{n_1'}(e^{-D_1})>f_{n_0}(e^{-D_0})$, and then
Proposition~\ref{cs:prop:tax} at $\Delta_1$, which lowers the count weakly
and raises the error weakly. The statement on the exit core is
\eqref{cs:eq:count} with $n_1=0$.
\end{proof}

Corollary~\ref{cs:cor:tick} is the statement on which arm~T of
Chapter~\ref{ch:prereg} rests. Its content for a tick-size experiment is
conditional three times over: on one of the two bridge assumptions, on the
membership of the pre-named markets in $\mathcal P$ (a population statement
about $V_0$, $n_0$ and $D_0$, for which an empirical stratum is a proxy), and
on the maintained hypotheses of the model. The two bridges agree on
$\mathcal P$ and on the exit core and disagree on $\mathcal M_-$, so a
response of opposite sign in thick sole-insider markets is evidence for the
clock bridge against the rent-tax bridge, and not evidence against the model.

\section{Verification status and what remains open}\label{cs:sec:open}

\begin{remark}[what is machine-checked]\label{cs:rem:lean}
A Lean~4 module over Mathlib (\texttt{DeltaComparativeCore}, listed in
Chapter~\ref{ch:lean-boundary}; no \texttt{sorry}, standard axioms only)
checks the following ingredients: existence, uniqueness and differentiability
of the root $r_n^*(q)$; the monopoly identity \eqref{cs:eq:dpi1} and the
strict decrease of $\hat\pi_1$; the parametrization \eqref{cs:eq:Dx},
\eqref{cs:eq:Thetax} and the root bounds of Lemma~\ref{cs:lem:param}; the
ratio $H_n$, its decomposition \eqref{cs:eq:Hn-pf}, $H_n(n+1)=1$, $H_n'<1$ and
the slope inequality $2D'-H_n'>0$ at every equilibrium point for $n\ge2$; and
the strict increase of $\Delta\mapsto f_n(e^{-\nu\Delta})$ for $n\ge1$
(Lemma~\ref{cs:lem:fn-mono}(2)). Not formalized: the passage from the slope
inequality to unimodality and the location $D_n^{\max}<\tfrac12$,
Lemma~\ref{cs:lem:fn-mono}(1,3), the constants of
Remark~\ref{cs:rem:constants}, and
Theorems~\ref{cs:thm:cs}--\ref{cs:thm:filter} with their corollaries. A
numerical check in the companion repository (12{,}000 random transitions
$(z,D_0,D_1)$ over all branches of Theorem~\ref{cs:thm:cs}, the mixed-entry
statements of Proposition~\ref{cs:prop:mixed} for two, three and five mixers,
and the reconstruction of $(n_0,G_{\max},k_{\mathrm{LB}},k_{\mathrm{UB}})$ in
a cross-section of 2{,}400 markets) found no violation; it supports and does
not replace the proofs.
\end{remark}

The following questions are open.
\begin{enumerate}
\item \emph{Tick size as a primitive.} An equilibrium model of the one-lot
 economy with a discrete price grid, from which the effect of the tick on
 rents, entry and error would follow, and which would decide between
 Assumptions~\ref{cs:ass:clock} and~\ref{cs:ass:tax} or replace both.
\item \emph{Sampling error.} Theorems~\ref{cs:thm:ident}
 and~\ref{cs:thm:filter} identify from population moments. A finite-sample
 version needs confidence-adjusted bounds for $k_{\mathrm{LB}}$ and
 $k_{\mathrm{UB}}$ and a classification rule for $n_0$ with controlled error.
\item \emph{The unsigned cases.} For duplication with a large overshoot
 ($n_0=1<n_1$, $D_1>D_{\mathrm{cross},2}$) and for duplication among
 incumbents ($2\le n_0<n_1$), Theorem~\ref{cs:thm:cs} gives the sign as an
 explicit inequality between two values of $f_n$; a description of the sign
 regions in the plane $(D_0,D_1)$ in closed form is not available.
\item \emph{Hand proofs of two orderings.} $D_2^{\max}<D_{\mathrm{cross},2}$
 and $f_1(e^{-D_2^{\max}})<f_2(e^{-1/2})$ are interval-certified only.
\item \emph{Beyond the maintained hypotheses.} Hidden entry (the count
 unobserved by the market maker; Appendix~\ref{app:hidden_entry}), mixed
 entry outside the cases of Proposition~\ref{cs:prop:mixed}, heterogeneous
 signals, non-Gaussian values, and an announcement date known in advance,
 for which the lead-time identity of Lemma~\ref{cs:lem:fn-mono}(1) fails.
\end{enumerate}
\par\endgroup

\chapter{Local nonlinear uniqueness of the linear equilibrium}\label{app:nonlinear_uniqueness}

% ===== module nu =====
\begingroup
\providecommand{\E}{}\renewcommand{\E}{\mathbb{E}}
\providecommand{\Var}{}\renewcommand{\Var}{\operatorname{Var}}
\providecommand{\Cov}{}\renewcommand{\Cov}{\operatorname{Cov}}
\providecommand{\HS}{}\renewcommand{\HS}{\mathrm{HS}}
\providecommand{\id}{}\renewcommand{\id}{\mathrm{id}}
\providecommand{\ip}{}\renewcommand{\ip}[2]{\langle #1, #2 \rangle}
\providecommand{\br}{}\renewcommand{\br}[1]{\langle #1 \rangle}

Theorem~\ref{bl:thm:rigid} shows that the linear equilibrium \(X^*(v) = n^{-1/2} v\) of the one-shot Gaussian auction with \(n \ge 1\) identically informed insiders admits no polynomial deformation to first order. Remark~\ref{bl:rem:rigid} leaves open whether other symmetric equilibria exist near \(X^*\), and whether anything can be said about the dynamic game outside the linear class. This appendix answers the first question locally, in a function space, first with an explicit radius of order \(10^{-6}\) and then, by a sharper computer-assisted estimate, with a radius of order \(10^{-1}\) to \(10^{-3}\) in the same norm. It locates exactly where the known global argument for one insider stops for several insiders, and it records what can and cannot be proved about the second question.

The results are the following.
\begin{enumerate}
\item Bayesian pricing against Gaussian noise is \(C^\infty\) and of linear growth for every Borel strategy (Lemma~\ref{nu:lem:bayes-smooth}). The first-order condition \(\mathcal{E}(X) = 0\) is therefore necessary for every symmetric pure-strategy equilibrium, without the differentiability assumption made before \eqref{bl:eq:Eop}.
\item In the orthonormal Hermite basis the operator \(M\) of Theorem~\ref{bl:thm:rigid} has two bands, \(M h_k = \mu_k h_k + \tau_k h_{k-2}\), with explicit entries (Theorem~\ref{nu:thm:hermite-bidiag}). This gives \((I - M)^{-1}\) in closed form and an explicit bound on its norm on every Hermite-Sobolev space (Theorem~\ref{nu:thm:upsilon}). For \(n = 2\) the constant mode decouples and the norm equals \(n + 1 = 3\).
\item Local uniqueness (Theorem~\ref{nu:thm:main}): for every \(n \ge 1\) there is an explicit radius \(r_{\mathrm{uniq}}(n) > 0\), of order \(10^{-6}\) for \(n \le 10\), such that \(X^*\) is the only symmetric pure-strategy equilibrium \(X^* + g\) with \(g \in C^2\) and \(\max\{\|g\|_\infty, \|\br{w} g'\|_\infty, \|\br{w}^2 g''\|_\infty\} < r_{\mathrm{uniq}}(n)\). The neighbourhood is a ball of this weighted \(C^2\) norm. Nothing is claimed for neighbourhoods in \(L^2(\gamma)\) or in a Hermite-Sobolev norm, and Proposition~\ref{nu:prop:tail-inversion} shows that in those norms the equilibrium map has no Lipschitz derivative at \(X^*\), so that the method does not transfer.
\item A macroscopic radius (Section~\ref{mr:sec:macro}). An exact splitting of the nonlinear remainder at \(X^*\) into a shift term and a Bayesian term gives an analytic uniqueness criterion for closed balls of the same norm (Theorem~\ref{mr:thm:criterion}). Its constants are bounded by machine for eight values of \(n\), which gives the radii \(0.10\) for \(n = 1\), \(0.045\) for \(n = 2\), \(0.025\) for \(n = 3\) and \(0.0026\) for \(n = 10\) (Theorem~\ref{mr:thm:radii}, computer-assisted in floating-point arithmetic with outward inflation). For these \(n\) the larger ball contains the ball of Theorem~\ref{nu:thm:main}; the two-point Lipschitz estimate of that theorem is not extended to the larger ball (Remark~\ref{mr:rem:relation}).
\item The global question (Section~\ref{mt:sec:mt}). The loss-saturation argument by which \citet{monteirotourky2026} prove global uniqueness for one insider does not extend to \(n \ge 2\): the universal bound on the noise traders' loss is strict in every symmetric equilibrium (Proposition~\ref{mt:prop:nosat}). Its counterpart is a conservation law along continuous symmetric equilibria and a sharp inequality with equality only at the linear equilibrium (Theorem~\ref{mt:thm:main}), which constrains any nonlinear continuous symmetric equilibrium (Corollary~\ref{mt:cor:region}) and does not exclude one.
\item For the dynamic game, two statements are proved and the rest is discussion. A symmetric equilibrium in gap-Markov strategies whose pricing error is independent of the public history is linear (Proposition~\ref{nu:thm:levy-cramer}); the independence hypothesis is strong. In continuous time with one insider, the linear pricing rule is the only one in a class of smooth Markov rules with exponentially bounded impact that satisfy a transversality condition (Proposition~\ref{nu:thm:ct-unique}); the necessary conditions used there are those of \citet{back1992} and \citet{cetin2018}, and the hypotheses are imposed on equilibrium objects. For one insider both statements are extended in Sections~\ref{dn:sec:overview} to~\ref{dn:sec:numerics}: Theorem~\ref{dn:thm:unique} removes the bound on the impact and the transversality condition, and Theorems~\ref{dn:thm:condaffine} and~\ref{dn:thm:psiaffine} and Corollary~\ref{dn:cor:gap} treat three discrete-time classes.
\end{enumerate}
Global uniqueness of the one-shot equilibrium for \(n \ge 2\) (equivalent to the moment inequality of Corollary~\ref{mt:cor:equiv}, for which there is numerical evidence only), and uniqueness in the discrete dynamic game beyond the classes named above, remain open (Section~\ref{nu:sec:numerics}).

\emph{Notation.} The symbols \(\beta\), \(\lambda\), \(\varsigma\), \(\psi\), \(M\), \(\mu_k\) and \(\mathcal{E}\) are those of Section~\ref{bl:sec:nonlinear}. In this appendix \(\gamma\) is the standard Gaussian measure (not a strategy coefficient), \(\alpha = n/(n+1)\) and \(\varrho = \sqrt{\alpha}\) are constants of the one-shot game (the signal correlation \(\rho\) of Chapter~\ref{ch:beyond-linear} equals one throughout), \(s\) is the standard deviation of noise per auction, and \(\ell \ge 0\) is a Sobolev order.

\section{Setting, Bayesian regularity and function spaces}\label{nu:sec:setting}

\subsection{The symmetric one-shot game and its normalization}

Let \(v \sim \mathcal{N}(0, \Sigma_0)\) with \(\Sigma_0 > 0\) be the value, observed by \(n \ge 1\) risk-neutral insiders, and let \(u \sim \mathcal{N}(0, s^2)\), \(s > 0\), be independent noise. When all insiders use a Borel strategy \(\tilde{X} : \mathbb{R} \to \mathbb{R}\), the aggregate order is \(\tilde{y} = n \tilde{X}(v) + u\) and the market maker sets \(\tilde{P}_{\tilde{X}}(\tilde{y}) = \E[v \mid n \tilde{X}(v) + u = \tilde{y}]\). The change of units
\[
 v = \sqrt{\Sigma_0}\,\hat{v}, \qquad u = s\,\hat{u}, \qquad \tilde{X}(\sqrt{\Sigma_0}\,\hat{v}) = s\,X(\hat{v}), \qquad \tilde{P}_{\tilde{X}}(s\,\hat{y}) = \sqrt{\Sigma_0}\,P_X(\hat{y})
\]
reduces the game to unit variances, \(v \sim \gamma := \mathcal{N}(0, 1)\) and \(u \sim \mathcal{N}(0, 1)\), with density \(\varphi(x) = (2\pi)^{-1/2} e^{-x^2/2}\). A deviation \(g = X - X^*\) in normalized units corresponds to \(s\,g(v/\sqrt{\Sigma_0})\) in physical units, where \(\tilde{X}^*(v) = s v/\sqrt{n \Sigma_0}\). Sections~\ref{nu:sec:setting} to~\ref{nu:sec:contraction} use normalized units, in which
\begin{equation}\label{nu:eq:linear-eq}
 X^*(v) = \beta v, \qquad \beta = \frac{1}{\sqrt{n}}, \qquad P^*(y) = \lambda y, \qquad \lambda = \frac{\sqrt{n}}{n + 1}, \qquad \varsigma^2 := \frac{1}{n + 1}.
\end{equation}
The expected profit of an insider of type \(v\) who submits \(x\) while the others use \(X\) is
\[
 \Pi_X(x; v) := x\,\E_u\bigl[v - P_X\bigl(x + (n - 1)X(v) + u\bigr)\bigr].
\]
A Borel function \(X\) is a \emph{symmetric pure-strategy equilibrium} if, for \(\gamma\)-almost every \(v\), the number \(X(v)\) maximizes \(\Pi_X(\cdot\,; v)\) over \(\mathbb{R}\).

\subsection{Smoothness of Bayesian pricing and the equilibrium equation}

In \citet{mclennan2017} and in Theorem~\ref{bl:thm:rigid} differentiability of \(P_X\) is derived under additional hypotheses or assumed. Since the noise density is smooth and bounded, no hypothesis on \(X\) is needed.

\begin{lemma}[Bayesian pricing for an arbitrary Borel strategy]\label{nu:lem:bayes-smooth}
Let \(X : \mathbb{R} \to \mathbb{R}\) be Borel. For \(y \in \mathbb{R}\) put
\begin{equation}\label{nu:eq:ZX}
 Z_X(y) := \int_{\mathbb{R}} \varphi\bigl(y - n X(w)\bigr)\,\gamma(dw) \in \bigl(0, (2\pi)^{-1/2}\bigr], \qquad \mu_{X, y}(dw) := \frac{\varphi\bigl(y - n X(w)\bigr)}{Z_X(y)}\,\gamma(dw),
\end{equation}
and write \(\E_{X, y}\), \(\Cov_{X, y}\) for expectation and covariance under \(\mu_{X, y}\).
\begin{enumerate}
\item Under \(\mu_{X, y}\) all moments of \(w\) and of \(X(w)\) are finite, \(P_X(y) = \E_{X, y}[w]\) belongs to \(C^\infty(\mathbb{R})\), and for every \(y\)
\begin{align}
 P_X'(y) &= n\,\Cov_{X, y}\bigl(w,\; X(w)\bigr), \label{nu:eq:PX-prime}\\
 P_X''(y) &= n^2\,\E_{X, y}\Bigl[\bigl(w - \E_{X, y}[w]\bigr)\bigl(X(w) - \E_{X, y}[X(w)]\bigr)^2\Bigr]. \label{nu:eq:PX-prime2}
\end{align}
\item If \(K \ge 0\) satisfies \(\gamma(\{|X| \le K\}) \ge \tfrac{1}{2}\), then \(|P_X(y)| \le |y| + n K + 2\) for all \(y\).
\item For every \(v\), \(\Pi_X(\cdot\,; v)\) is finite and \(C^\infty\). Every symmetric pure-strategy equilibrium satisfies, for \(\gamma\)-almost every \(v\) (for every \(v\) if \(X\) is continuous),
\begin{equation}\label{nu:eq:Eop-stein}
 \mathcal{E}(X)(v) := v - \E_u\Bigl[\bigl(1 + X(v) u\bigr)\,P_X\bigl(n X(v) + u\bigr)\Bigr] = 0.
\end{equation}
\item Whenever \(\E_u|P_X'(n X(v) + u)| < \infty\), Gaussian integration by parts gives the form \eqref{bl:eq:Eop},
\begin{equation}\label{nu:eq:Eop}
 \mathcal{E}(X)(v) = v - \E_u\bigl[P_X\bigl(n X(v) + u\bigr)\bigr] - X(v)\,\E_u\bigl[P_X'\bigl(n X(v) + u\bigr)\bigr].
\end{equation}
\end{enumerate}
\end{lemma}

\begin{proof}
(1) Put \(C_j := \sup_z |z|^j \varphi(z) < \infty\). Since \(|n X(w)| \le |y| + |y - n X(w)|\), the function \(w \mapsto |X(w)|^j \varphi(y - n X(w))\) is bounded by a constant that is locally bounded in \(y\); moments of \(w\) are finite because \(\varphi \le C_0\). For \(f\) with \(\int |f|(1 + |w|)\,d\gamma < \infty\) put \(N_f(y) := \int f(w) \varphi(y - n X(w))\,\gamma(dw)\). The \(y\)-derivatives of \(\varphi(y - n X(w))\) are bounded uniformly in \(w\), so \(N_f \in C^\infty\) by dominated convergence, with \(N_f'(y) = \int f(w)(n X(w) - y)\varphi(y - n X(w))\,\gamma(dw)\). Hence \(Z_X = N_1\) and \(P_X = N_w / Z_X\) are \(C^\infty\), and
\[
 \frac{d}{dy}\E_{X, y}[f] = \E_{X, y}\bigl[f\,(n X - y)\bigr] - \E_{X, y}[f]\,\E_{X, y}[n X - y] = n\,\Cov_{X, y}(f, X).
\]
The same computation applies to \(f = X\) and \(f = w X\), by the bound on \(|X|^j \varphi(y - n X)\). With \(f = w\) this is \eqref{nu:eq:PX-prime}. Differentiating \(\Cov_{X, y}(w, X) = \E_{X, y}[w X] - \E_{X, y}[w]\E_{X, y}[X]\) once more gives \(n\) times the third joint central moment of \((w, X, X)\), which is \eqref{nu:eq:PX-prime2}.

(2) On \(\{|X| \le K\}\) we have \(|y - n X(w)| \le |y| + n K\), so \(Z_X(y) \ge \tfrac{1}{2}\varphi(|y| + n K)\). For \(\varrho_0 > 0\), \(\int_{|w| > \varrho_0} |w| \varphi(y - n X(w))\,\gamma(dw) \le \varphi(0)\cdot 2\varphi(\varrho_0)\). Hence
\[
 |P_X(y)| \le \varrho_0 + \frac{2\varphi(0)\varphi(\varrho_0)}{\tfrac{1}{2}\varphi(|y| + n K)},
\]
and \(\varrho_0 = |y| + n K\) gives \(|P_X(y)| \le |y| + n K + 4\varphi(0) \le |y| + n K + 2\).

(3) Some \(K\) as in (2) exists, so \(P_X\) is continuous with linear growth. Then \(x \mapsto \int P_X(y)\varphi(y - x - c)\,dy\) is \(C^\infty\) for every \(c\), with derivative \(\int P_X(y)(y - x - c)\varphi(y - x - c)\,dy\), and \(\Pi_X(\cdot\,; v)\) is \(C^\infty\). At a maximizer \(x = X(v)\), with \(c = (n - 1)X(v)\) and \(u = y - n X(v)\),
\[
 0 = \partial_x \Pi_X(X(v); v) = v - \E_u\bigl[P_X(n X(v) + u)\bigr] - X(v)\,\E_u\bigl[u\,P_X(n X(v) + u)\bigr],
\]
which is \eqref{nu:eq:Eop-stein}. If \(X\) is continuous, \(\mathcal{E}(X)\) is continuous and vanishes everywhere.

(4) For \(f \in C^1\) with \(\E_u|f'(c + u)| < \infty\) and linear growth, \(\E_u[u f(c + u)] = \E_u[f'(c + u)]\).
\end{proof}

\subsection{Function spaces}

Let \(\mathrm{He}_k(v) := (-1)^k\allowbreak e^{v^2/2}\allowbreak\frac{d^k}{dv^k} e^{-v^2/2}\) be the Hermite polynomials in the probabilists' normalization, so that \(h_k :=\allowbreak \mathrm{He}_k /\allowbreak \sqrt{k!}\), \(k \ge 0\), is an orthonormal basis of \(L^2(\gamma)\). Put \(\br{w} := \sqrt{1 + w^2}\) and \(\|f\|_\infty := \sup_{w} |f(w)|\).

\begin{definition}[Hermite-Sobolev spaces and the weighted \(C^2\) space]\label{nu:def:spaces}
For \(\ell \ge 0\), the Hermite-Sobolev space of order \(\ell\) is
\begin{equation}\label{nu:eq:Hs}
 \mathcal{H}^\ell(\gamma) := \Bigl\{ g = \sum_{k \ge 0} \hat{g}_k h_k \in L^2(\gamma) \;:\; \|g\|_{\mathcal{H}^\ell(\gamma)}^2 := \sum_{k \ge 0} (1 + k)^\ell \hat{g}_k^2 < \infty \Bigr\}, \qquad \hat{g}_k := \ip{g}{h_k}_{L^2(\gamma)}.
\end{equation}
The weighted space \(\mathcal{W}\) consists of all \(g \in C^2(\mathbb{R})\) with
\begin{equation}\label{nu:eq:Ws}
 \|g\|_{\mathcal{W}} := \max\Bigl\{ \|g\|_\infty,\; \bigl\|\br{w}\,g'(w)\bigr\|_\infty,\; \bigl\|\br{w}^2\,g''(w)\bigr\|_\infty \Bigr\} < \infty .
\end{equation}
Its affine extension is \(\widetilde{\mathcal{W}} := \mathbb{R}\,\id \oplus \mathcal{W}\), the functions \(\tilde{g}(w) = b w + g(w)\) with \(b \in \mathbb{R}\), \(g \in \mathcal{W}\), normed by \(|b| + \|g\|_{\mathcal{W}}\).
\end{definition}

Since \(\gamma\) is a probability measure, \(\mathcal{W} \subset L^2(\gamma)\) and \(\|g\|_{L^2(\gamma)} \le \|g\|_{\mathcal{W}}\). Intersecting \(\mathcal{W}\) with \(\mathcal{H}^\ell(\gamma)\) and adding \(\|g\|_{\mathcal{H}^\ell(\gamma)}\) to the maximum in \eqref{nu:eq:Ws} gives a smaller space with a larger norm; every statement proved below for balls of \(\mathcal{W}\) holds for the corresponding balls of such a space, and the Hermite-Sobolev part of the norm plays no role in the estimates.

\begin{lemma}[completeness and examples]\label{nu:lem:banach}
\((\mathcal{W}, \|\cdot\|_{\mathcal{W}})\) and \(\widetilde{\mathcal{W}}\) are Banach spaces. \(\mathcal{W}\) contains the constants, \(\tanh\), \(\arctan\), \(w/\br{w}\), the rational functions \(p_1/p_2\) with \(\deg p_1 \le \deg p_2\) and \(p_2\) without real zeros, the Schwartz functions and \(C^2_c(\mathbb{R})\). It contains no nonconstant polynomial.
\end{lemma}

\begin{proof}
If \((g_m)\) is Cauchy in \(\mathcal{W}\), then \(g_m\), \(\br{w} g_m'\) and \(\br{w}^2 g_m''\) converge uniformly to continuous \(\bar{g}\), \(f_1\), \(f_2\). Uniform convergence of derivatives on compact intervals gives \(\bar{g} \in C^2\) with \(\bar{g}' = f_1/\br{w}\) and \(\bar{g}'' = f_2/\br{w}^2\), so \(g_m \to \bar{g}\) in \(\mathcal{W}\). In \(\widetilde{\mathcal{W}}\) the decomposition \(\tilde{g} = b\,\id + g\) is unique because \(b = \lim_{|w| \to \infty} \tilde{g}(w)/w\), so \(\widetilde{\mathcal{W}} \cong \mathbb{R} \times \mathcal{W}\). The examples are checked by differentiation; a nonconstant polynomial is unbounded.
\end{proof}

The next proposition explains why the uniqueness theorem is stated in \(\mathcal{W}\) and not in a Hermite-Sobolev space. It uses the linearization \(D\mathcal{E}(X^*)[g] = -\sqrt{n}\,(I - M) g\) of Theorem~\ref{bl:thm:rigid}, which is defined by \eqref{nu:eq:psi0} and \eqref{nu:eq:M0} below for every \(g\) of polynomial growth.

\begin{proposition}[the equilibrium map has no Lipschitz derivative in \(\mathcal{H}^\ell(\gamma)\)]\label{nu:prop:tail-inversion}
Fix \(n \ge 1\) and \(\ell \ge 0\). For \(R \ge 2\) let \(F_R \in C^\infty(\mathbb{R})\) satisfy
\begin{enumerate}
\item[(a)] \(F_R(v) = v\) for \(v \le R - 1\) and for \(v \ge 41 R\), and \(F_R(v) = 5 v\) for \(R \le v \le 2 R\);
\item[(b)] \(v \le F_R(v) \le 5 v\) for \(v \ge R - 1\), \(F_R \le 5 R\) on \([R - 1, R]\), and \(F_R \ge 10 R\) on \([2 R, 41 R]\);
\item[(c)] \(\sup_v |F_R^{(j)}(v)| \le C_j R\) for all \(j \ge 1\), with \(C_j\) independent of \(R\).
\end{enumerate}
Put \(g_R := \beta(F_R - \id) \in C_c^\infty(\mathbb{R})\). Then \(\|g_R\|_{\mathcal{H}^\ell(\gamma)} \to 0\) as \(R \to \infty\), and
\[
 \lim_{R \to \infty} \frac{\bigl\|\mathcal{E}(X^* + g_R) - D\mathcal{E}(X^*)[g_R]\bigr\|_{L^2(\gamma)}}{\|g_R\|_{\mathcal{H}^\ell(\gamma)}^2} = +\infty .
\]
Consequently there is no neighbourhood of \(X^*\) in \(X^* + \mathcal{H}^\ell(\gamma)\) on which \(\mathcal{E}\) is a Fr\'echet differentiable map into \(L^2(\gamma)\) with Lipschitz derivative.
\end{proposition}

Functions \(F_R\) with (a) to (c) exist. Fix a smooth nondecreasing \(\vartheta\) with \(\vartheta = 0\) on \((-\infty, 0]\) and \(\vartheta = 1\) on \([1, \infty)\). Take \(F_R(v) = v(1 + 4\vartheta(v - R + 1))\) on \([R - 1, R]\), and \(F_R(v) = R\,\Theta(v/R)\) on \([2 R, 41 R]\) with \(\Theta(x) := (5 - 4\chi(x))\,x\), \(\chi(x) := \vartheta((x - 20)/20)\). Then \(\Theta(x) = 5 x\) on \([2, 20]\), \(\Theta(x) = x\) on \([40, 41]\), and \(\max\{10, x\} \le \Theta(x) \le 5 x\) on \([2, 41]\), because \(5 x \ge 10\) for \(x \ge 2\) and \(\Theta(x) \ge x \ge 20\) for \(x \ge 20\).

\begin{proof}
\emph{Smallness.} Let \(L f := -f'' + v f'\), so that \(L h_k = k h_k\), and let \(m \ge \ell/2\) be an integer. Then \(\|g_R\|_{\mathcal{H}^\ell(\gamma)} \le \|(I + L)^m g_R\|_{L^2(\gamma)}\). On \(\operatorname{supp} g_R \subset [R - 1, 41 R]\), (c) gives \(|(I + L)^m g_R| \le C R^{m + 1}\), and \(\gamma([R - 1, \infty)) \le e^{-(R - 1)^2/2}\). Hence
\begin{equation}\label{nu:eq:gR-small}
 \|g_R\|_{\mathcal{H}^\ell(\gamma)} \le C R^{m + 1} e^{-(R - 1)^2/4}.
\end{equation}

\emph{The posterior on a window.} Put \(X := X^* + g_R = \beta F_R\), \(J_R := [(1 + \tfrac{1}{5n}) R,\; (1 + \tfrac{1}{4n}) R] \subset [R, 2R]\) and \(\epsilon := 1/(10\sqrt{n})\). Let \(v \in J_R\), \(|u| \le \epsilon R\) and \(y := n X(v) + u = 5\sqrt{n}\,v + u\). The unnormalized posterior density of \(w\) given \(y\) is \(\pi_y(w) := \varphi(y - \sqrt{n} F_R(w))\varphi(w)\). On the plateau \([R, 2R]\),
\[
 \pi_y(w) = \frac{1}{2\pi}\exp\Bigl(-\frac{y^2}{2(25 n + 1)}\Bigr)\exp\Bigl(-\frac{25 n + 1}{2}(w - c_y)^2\Bigr), \qquad c_y := \frac{25 n\,v + 5\sqrt{n}\,u}{25 n + 1}.
\]
Since \(5\sqrt{n}\,\epsilon = \tfrac{1}{2}\), \(c_y \ge R + 3 R/(25 n + 1)\) and \(c_y \le 1.3 R\), so the Gaussian factor puts all but \(2\exp(-4.5 R^2/(25 n + 1))\) of its mass on the plateau. Moreover \(y \le \sqrt{n}\,R\,(5 + 1.35/n)\), so that \(y^2/(2(25 n + 1)) \le (\tfrac{1}{2} + 0.31/n) R^2\). Outside the plateau, (a) and (b) give:
for \(w \le R - 1\), \(y - \sqrt{n}\,w \ge 3\sqrt{n}\,R\) and \(\pi_y(w) \le \varphi(w) e^{-4.5 n R^2}\);
for \(w \in [R - 1, R]\), \(y - \sqrt{n} F_R(w) \ge 5\sqrt{n}(v - R) - \epsilon R \ge 0.9 R/\sqrt{n}\) and \(\pi_y(w) \le \exp(-\tfrac{1}{2}(R - 1)^2 - 0.4 R^2/n)\);
for \(w \ge 2 R\), \(\sqrt{n} F_R(w) - y \ge 3.65\sqrt{n}\,R\) and \(\pi_y(w) \le \varphi(w) e^{-6.6 n R^2}\).
Each of these exponents exceeds the plateau exponent by at least \(0.09 R^2/n - R\). Therefore there are \(\delta_n > 0\) and \(C_n\) with
\begin{equation}\label{nu:eq:window-price}
 \bigl|P_X(y) - c_y\bigr| \le C_n e^{-\delta_n R^2} \qquad \text{for } v \in J_R,\ |u| \le \epsilon R,\ R \ge C_n .
\end{equation}

\emph{The nonlinear term.} For \(R \ge 2\), \(X(w) = \beta w\) on \([-1, 1]\) and \(\gamma([-1, 1]) > \tfrac{1}{2}\), so Lemma~\ref{nu:lem:bayes-smooth}(2) gives \(|P_X(y)| \le |y| + \sqrt{n} + 2\) for all \(y\), uniformly in \(R\). Split the expectation in \eqref{nu:eq:Eop-stein} at \(|u| = \epsilon R\). The part \(|u| > \epsilon R\) is at most \(C_n R^3 e^{-\epsilon^2 R^2/2}\); on \(|u| \le \epsilon R\) replace \(P_X(y)\) by \(c_y\) using \eqref{nu:eq:window-price}, and then extend to all \(u\) at the same cost. Since \(X(v) = 5\beta v\) and \(\E_u[(1 + 5\beta v u)(25 n v + 5\sqrt{n}\,u)] = 25(n + 1) v\),
\begin{equation}\label{nu:eq:window-E}
 \mathcal{E}(X)(v) = -\frac{24}{25 n + 1}\,v + O\bigl(e^{-\delta_n R^2}\bigr) \qquad \text{uniformly on } J_R .
\end{equation}

\emph{The linear term.} By \eqref{nu:eq:M0} and Gaussian integration by parts, \((M g)(v) = -n^{-1/2}\E_u[(1 + n^{-1/2} v u)\psi_{X^*}[g](\sqrt{n}\,v + u)]\). For \(v \in J_R\) and \(y = \sqrt{n}\,v + u\), \(\lambda y \le (1 - \tfrac{3}{4(n + 1)}) R + \lambda |u|\), and \(g_R(\lambda y + \zeta) \ne 0\) requires \(\lambda y + \zeta \ge R - 1\), an event of probability at most \(C_n e^{-\delta_n R^2}\) under \((u, \zeta)\). With \(|g_R| \le 164\beta R\) and the Cauchy-Schwarz inequality, \(|(M g_R)(v)| \le C_n R^3 e^{-\delta_n R^2}\) on \(J_R\), so
\[
 D\mathcal{E}(X^*)[g_R](v) = -\sqrt{n}\,g_R(v) + O\bigl(e^{-\delta_n R^2}\bigr) = -4 v + O\bigl(e^{-\delta_n R^2}\bigr) \qquad \text{on } J_R .
\]

\emph{Conclusion.} By \eqref{nu:eq:window-E}, \(\mathcal{E}(X)(v) - D\mathcal{E}(X^*)[g_R](v) = \frac{100 n - 20}{25 n + 1}\,v + o(1) \ge 3 R\) on \(J_R\) for large \(R\) (here \(\delta_n > 0\) and \(C_n\) denote constants that depend only on \(n\) and may change from line to line), and \(\gamma(J_R) \ge \frac{R}{20 n}\varphi(1.25 R)\). Hence the numerator is at least \(\delta_n R^{3/2} e^{-(25/64) R^2}\), and with \eqref{nu:eq:gR-small} the ratio is at least \(\delta_n R^{-2m - 1/2} e^{(7/64) R^2 - R} \to \infty\). If \(\mathcal{E}\) were Fr\'echet differentiable near \(X^*\) with Lipschitz derivative, its derivative at \(X^*\) would agree with the directional derivative \(D\mathcal{E}(X^*)\) on \(C_c^\infty\) (Lemma~\ref{nu:lem:frechet-decomp} at \(g = 0\)) and the ratio would be bounded.
\end{proof}

\begin{remark}[what the proposition does and does not say]\label{nu:rem:tail}
The same computation shows that the remainder is not \(O(\|g\|_{\mathcal{H}^\ell(\gamma)}^{p})\) for any \(p > 25/16\). It does not show that \(\mathcal{E}\) fails to be Fr\'echet differentiable at \(X^*\) in \(\mathcal{H}^\ell(\gamma)\), and it does not produce equilibria: the strategies \(X^* + g_R\) are far from \(X^*\) in the sup norm and are not equilibria. The mechanism is that a perturbation which is negligible in \(L^2(\gamma)\) can be large on a set of small Gaussian mass and reorganize the posterior for order flows generated there. A Newton argument with a Lipschitz derivative needs a norm that sees such perturbations, and \(\|\cdot\|_{\mathcal{W}}\) is one such norm. For the family \(g_R(v) = \beta v e^{-2(v - R)^2}\) at \(n = 2\), numerical quadrature gives \(\|g_R\|_{L^2(\gamma)} = 0.229,\ 0.0840,\ 0.0182\) and remainder ratios \(\|\mathcal{E}(X^* + g_R) - D\mathcal{E}(X^*)[g_R]\|_{L^2(\gamma)}/\|g_R\|_{L^2(\gamma)} = 1.02,\ 1.39,\ 1.59\) at \(R = 2.5,\ 3.5,\ 4.5\). This is a numerical observation at three points; it suggests, and does not prove, that differentiability already fails at first order in \(L^2(\gamma)\).
\end{remark}

\section{Hermite structure and invertibility of \texorpdfstring{\(I - M\)}{I - M}}\label{nu:sec:hermite}

At \(X^* = \beta\,\id\) the linearization of Theorem~\ref{bl:thm:rigid} reads \(D\mathcal{E}(X^*)[g] = -\sqrt{n}\,(I - M) g\), since \((n + 1)\lambda = \sqrt{n}\), with
\begin{align}
 \psi_{X^*}[g](y) &:= n\,\E_\zeta\Bigl[\zeta\Bigl(\frac{y}{n + 1} - \sqrt{n}\,\zeta\Bigr)\,g(\lambda y + \zeta)\Bigr], \qquad \zeta \sim \mathcal{N}\Bigl(0,\; \frac{1}{n + 1}\Bigr), \label{nu:eq:psi0}\\
 (M g)(v) &:= -\frac{1}{\sqrt{n}}\Bigl(\E_u\bigl[\psi_{X^*}[g](\sqrt{n}\,v + u)\bigr] + \frac{v}{\sqrt{n}}\,\E_u\bigl[\psi_{X^*}[g]'(\sqrt{n}\,v + u)\bigr]\Bigr). \label{nu:eq:M0}
\end{align}
In the monomial basis used in Theorem~\ref{bl:thm:rigid}, \(M\) is triangular with a full upper triangle within each parity class. In the Hermite basis it has two bands.

\begin{theorem}[Hermite form of \(M\)]\label{nu:thm:hermite-bidiag}
Let \(n \ge 1\), \(\alpha := \frac{n}{n + 1}\) and \(\varrho := \sqrt{\alpha}\).
\begin{enumerate}
\item For every \(k \ge 0\),
\begin{equation}\label{nu:eq:psi-hermite}
 \psi_{X^*}[h_k](y) = \frac{\sqrt{n}\,(k - n)}{n + 1}\,\varrho^k\,h_k\Bigl(\frac{y}{\sqrt{n + 1}}\Bigr).
\end{equation}
\item For every \(k \ge 0\),
\begin{equation}\label{nu:eq:M-hermite}
 M h_k = \mu_k h_k + \tau_k h_{k - 2} \qquad (\tau_0 = \tau_1 := 0),
\end{equation}
where \(\mu_k\) is the number \eqref{bl:eq:mu} and
\begin{equation}\label{nu:eq:mu-tau}
 \mu_k = \alpha^{k - 1}\,\frac{n^2 - k^2}{(n + 1)^2}, \qquad \tau_k = \alpha^{k - 1}\,\frac{(n - k)\sqrt{k(k - 1)}}{(n + 1)^2} \quad (k \ge 2).
\end{equation}
\item Let \(0 < \omega_0 \le \omega_1 \le \cdots\) and \(\mathcal{H}_\omega(\gamma) := \{g : \sum_k \omega_k \hat{g}_k^2 < \infty\}\); the choice \(\omega_k = (1 + k)^\ell\) gives \(\mathcal{H}^\ell(\gamma)\). On \(\mathcal{H}_\omega(\gamma)\) the operator defined by \eqref{nu:eq:M-hermite} is trace class, preserves parity, and has spectrum \(\{\mu_k : k \ge 0\} \cup \{0\}\), so that \(\min_k (1 - \mu_k) = 1 - \mu_0 = \frac{1}{n + 1}\). The inverse of \(I - M\) is
\begin{equation}\label{nu:eq:green-hermite}
 (I - M)^{-1} h_k = \sum_{j=0}^{\lfloor k/2 \rfloor} \Gamma_{k - 2j, k}\,h_{k - 2j}, \qquad \Gamma_{k - 2j, k} := \frac{\prod_{i=0}^{j-1} \tau_{k - 2i}}{\prod_{i=0}^{j} (1 - \mu_{k - 2i})}.
\end{equation}
\end{enumerate}
\end{theorem}

\begin{proof}
(1) Put \(\tilde{y} := y/\sqrt{n + 1}\), so that \(\lambda y = \varrho\,\tilde{y}\) and \(\zeta = \sqrt{1 - \varrho^2}\,Z\) with \(Z \sim \mathcal{N}(0, 1)\). The Ornstein-Uhlenbeck operator \((U_\varrho f)(\tilde{y}) := \E_Z[f(\varrho\tilde{y} + \sqrt{1 - \varrho^2}\,Z)]\) satisfies \(U_\varrho \mathrm{He}_m = \varrho^m \mathrm{He}_m\), and \(\mathrm{He}_k' = k\,\mathrm{He}_{k - 1}\). By \eqref{bl:eq:psi},
\[
 \psi_{X^*}[g](y) = \frac{n}{(n + 1)^2}\,y\,U_\varrho(g')(\tilde{y}) - \frac{n\sqrt{n}}{n + 1}\,U_\varrho(g)(\tilde{y}) - \frac{n\sqrt{n}}{(n + 1)^2}\,U_\varrho(g'')(\tilde{y}).
\]
For \(g = \mathrm{He}_k\), using \(y = \sqrt{n + 1}\,\tilde{y}\) and \(\tilde{y}\,\mathrm{He}_{k - 1} = \mathrm{He}_k + (k - 1)\mathrm{He}_{k - 2}\),
\begin{align*}
 \psi_{X^*}[\mathrm{He}_k](y) &= \frac{n k\,\varrho^{k - 1}}{(n + 1)^{3/2}}\bigl(\mathrm{He}_k(\tilde{y}) + (k - 1)\mathrm{He}_{k - 2}(\tilde{y})\bigr) \\
 &\quad - \frac{n\sqrt{n}}{n + 1}\,\varrho^k\,\mathrm{He}_k(\tilde{y}) - \frac{n\sqrt{n}}{(n + 1)^2}\,k(k - 1)\varrho^{k - 2}\,\mathrm{He}_{k - 2}(\tilde{y}).
\end{align*}
Since \(\varrho/\sqrt{n + 1} = \sqrt{n}/(n + 1)\), the two \(\mathrm{He}_{k - 2}\) terms cancel, and the coefficient of \(\mathrm{He}_k(\tilde{y})\) is \(\varrho^k \sqrt{n}\,(k - n)/(n + 1)\). Division by \(\sqrt{k!}\) gives \eqref{nu:eq:psi-hermite}.

(2) Write \(\psi_{X^*}[\mathrm{He}_k](y) = A_k \mathrm{He}_k(y/\sqrt{n + 1})\) with \(A_k := \sqrt{n}\,(k - n)\varrho^k/(n + 1)\). For \(y = \sqrt{n}\,v + u\), \(y/\sqrt{n + 1} = \varrho v + \sqrt{1 - \varrho^2}\,u\), so \(\E_u[\psi_{X^*}[\mathrm{He}_k](\sqrt{n}\,v + u)] = A_k \varrho^k \mathrm{He}_k(v)\) and
\[
 \frac{v}{\sqrt{n}}\,\E_u\bigl[\psi_{X^*}[\mathrm{He}_k]'(\sqrt{n}\,v + u)\bigr] = \frac{A_k k\,\varrho^{k - 1}}{\sqrt{n(n + 1)}}\,v\,\mathrm{He}_{k - 1}(v) = \frac{A_k \varrho^k k}{n}\bigl(\mathrm{He}_k(v) + (k - 1)\mathrm{He}_{k - 2}(v)\bigr).
\]
Inserting both into \eqref{nu:eq:M0}, with \(-A_k \varrho^k/\sqrt{n} = \alpha^k (n - k)/(n + 1)\) and \(\mathrm{He}_{k - 2}/\sqrt{k!} = h_{k - 2}/\sqrt{k(k - 1)}\), gives \eqref{nu:eq:M-hermite} and \eqref{nu:eq:mu-tau}.

(3) In the orthonormal basis \(\tilde{h}_k := \omega_k^{-1/2} h_k\) of \(\mathcal{H}_\omega(\gamma)\), \(M \tilde{h}_k = \mu_k \tilde{h}_k + \tilde{\tau}_k \tilde{h}_{k - 2}\) with \(|\tilde{\tau}_k| = |\tau_k|\sqrt{\omega_{k - 2}/\omega_k} \le |\tau_k|\). Since \(\alpha < 1\), \(\sum_k |\mu_k| + \sum_k |\tau_k| < \infty\), so \(M\) is a norm-convergent sum of rank-one operators with summable norms, hence trace class and compact. Every nonzero spectral value \(\nu\) is then an eigenvalue. Let \(M g = \nu g\) with \(g = \sum_k c_k \tilde{h}_k\); then \((\nu - \mu_k) c_k = \tilde{\tau}_{k + 2} c_{k + 2}\) for all \(k\). If \(\nu \notin \{\mu_k\}\), choose \(k_0\) with \(|\mu_k| \le |\nu|/2\) and \(|\tau_{k + 2}| \le |\nu|/4\) for \(k \ge k_0\); then \(|c_k| \le \tfrac{1}{2}|c_{k + 2}| \le \cdots \le 2^{-j}|c_{k + 2j}| \to 0\), so \(c_k = 0\) for \(k \ge k_0\), and downward induction with \(\nu \ne \mu_k\) gives \(g = 0\). Conversely each \(\mu_{k_0}\) is an eigenvalue, because \(\operatorname{span}\{h_{k_0}, h_{k_0 - 2}, \dots\}\) is invariant and \(M\) is triangular on it with diagonal entries \(\mu_{k_0}, \mu_{k_0 - 2}, \dots\). The value \(0\) belongs to the spectrum of a compact operator on an infinite-dimensional space. By Theorem~\ref{bl:thm:rigid}, \(\mu_k \le \mu_0 = \alpha\). Finally \eqref{nu:eq:green-hermite} is verified by applying \(I - M\) to the right-hand side and using \(\Gamma_{k - 2j, k}(1 - \mu_{k - 2j}) = \tau_{k - 2j + 2}\,\Gamma_{k - 2j + 2, k}\) for \(j \ge 1\); boundedness of the inverse is part of Theorem~\ref{nu:thm:upsilon}.
\end{proof}

On polynomials the operator of \eqref{nu:eq:M-hermite} is the operator \(M\) of \eqref{nu:eq:M0}; it is its unique bounded extension to \(\mathcal{H}_\omega(\gamma)\). An independent numerical check, which builds the matrix \(\ip{h_j}{M h_k}\) from \eqref{nu:eq:psi0} and \eqref{nu:eq:M0} by Gauss-Hermite quadrature without using \eqref{nu:eq:psi-hermite}, reproduces \eqref{nu:eq:mu-tau} to \(10^{-15}\) for \(n \le 7\) and \(k \le 14\), with all other entries below \(10^{-15}\).

\begin{theorem}[bound on the inverse]\label{nu:thm:upsilon}
Fix \(n \ge 1\) and \(\ell \ge 0\).
\begin{enumerate}
\item For every \(k \ge 2\),
\begin{equation}\label{nu:eq:shift-ratio}
 \frac{|\tau_k|}{1 - \mu_k} \le \vartheta_*(n) := \max\Bigl\{\frac{3}{8},\; \frac{n - 2}{n + 2}\Bigr\} < 1.
\end{equation}
\item Put \(\mu_2^+ := \max\{0, \mu_2\}\), \(\Upsilon_+(n) := \frac{1}{(1 - \mu_2^+)(1 - \vartheta_*(n))}\), \(a_{n, \ell} := (n + 1)\,3^{-\ell/2}\,|\tau_2|\,\Upsilon_+(n)\) and \(S_{n, \ell} := (n + 1)^2 + a_{n, \ell}^2 + \Upsilon_+(n)^2\). Then \(I - M\) is an isomorphism of \(\mathcal{H}^\ell(\gamma)\) and
\begin{equation}\label{nu:eq:upsilon-def}
 \begin{aligned}
 \bigl\|(I - M)^{-1}\bigr\|_{\mathcal{H}^\ell(\gamma) \to \mathcal{H}^\ell(\gamma)} &\le \Upsilon_\ell(n) \\
 &:= \max\Biggl\{ \frac{n + 1}{2(1 - \vartheta_*(n))},\; \biggl(\frac{S_{n, \ell} + \sqrt{S_{n, \ell}^2 - 4(n + 1)^2 \Upsilon_+(n)^2}}{2}\biggr)^{1/2} \Biggr\}.
 \end{aligned}
\end{equation}
\item For every \(n\), \(\|(I - M)^{-1}\|_{\mathcal{H}^\ell(\gamma) \to \mathcal{H}^\ell(\gamma)} \ge n + 1\). For \(n = 2\), \(\tau_2 = 0\) and \(\|(I - M)^{-1}\|_{\mathcal{H}^\ell(\gamma) \to \mathcal{H}^\ell(\gamma)} = \Upsilon_\ell(2) = 3\) for every \(\ell \ge 0\).
\end{enumerate}
\end{theorem}

\begin{proof}
(1) Let first \(2 \le k < n\). By Bernoulli's inequality \(\alpha^{-(k - 1)} = (1 + \frac{1}{n})^{k - 1} \ge 1 + \frac{k - 1}{n}\), so
\[
 \alpha^{-(k - 1)}(n + 1)^2 (1 - \mu_k) \ge (n + 1)^2\Bigl(1 + \frac{k - 1}{n}\Bigr) - (n^2 - k^2) > k^2 + n k,
\]
while \(\alpha^{-(k - 1)}(n + 1)^2 \tau_k = (n - k)\sqrt{k(k - 1)} < n k - k^2\). Hence \(\frac{\tau_k}{1 - \mu_k} < \frac{n - k}{n + k} \le \frac{n - 2}{n + 2}\).

Let now \(k \ge \max\{2, n\}\). If \(k = n\), \(\tau_k = 0\). If \(k > n\), then \(\mu_k < 0\) and
\[
 (1 - \mu_k) - |\tau_k| = 1 + \frac{\alpha^{k - 1}(k - n)}{(n + 1)^2}\bigl(k + n - \sqrt{k(k - 1)}\bigr) > 1,
\]
so \(\frac{|\tau_k|}{1 - \mu_k} < \frac{|\tau_k|}{1 + |\tau_k|}\). It remains to bound \(|\tau_k|\). From \(\ln(1 + t) \ge \frac{2t}{2 + t}\) with \(t = 1/n\), \(\alpha^k \le e^{-x}\) with \(x := \frac{2k}{2n + 1}\). With \(\sqrt{k(k - 1)} < k\) and \(k(k - n) = \frac{(2n + 1)^2}{4}\,x\bigl(x - \frac{2n}{2n + 1}\bigr)\),
\[
 |\tau_k| < \frac{n + 1}{n}\,e^{-x}\,\frac{(2n + 1)^2}{4(n + 1)^2}\,x\Bigl(x - \frac{2n}{2n + 1}\Bigr) \le \frac{9}{8}\,e^{-x}\,x\Bigl(x - \frac{2}{3}\Bigr),
\]
because \(\frac{(2n + 1)^2}{4n(n + 1)} \le \frac{9}{8}\) and \(\frac{2n}{2n + 1} \ge \frac{2}{3}\). The function \(e^{-x} x(x - \frac{2}{3})\) is maximal on \((\frac{2}{3}, \infty)\) at \(x = \frac{4 + \sqrt{10}}{3}\), where it equals \(0.3774\ldots\). Hence \(|\tau_k| < 0.43 < \frac{3}{5}\) and \(\frac{|\tau_k|}{1 - \mu_k} < \frac{3/5}{1 + 3/5} = \frac{3}{8}\).

(2) In the orthonormal basis \(\tilde{h}_k = (1 + k)^{-\ell/2} h_k\), \(\mathcal{H}^\ell(\gamma) = \mathcal{H}_{\mathrm{odd}}^\ell \oplus \mathcal{H}_{\mathrm{even}}^\ell\) orthogonally, and both summands are invariant.

\emph{Odd part.} Write \(I - M = D - T\) with \(D \tilde{h}_k = (1 - \mu_k)\tilde{h}_k\) and \(T \tilde{h}_k = \tau_k(\frac{k - 1}{k + 1})^{\ell/2}\tilde{h}_{k - 2}\). The vectors \(T D^{-1}\tilde{h}_{2m + 1}\), \(m \ge 1\), are pairwise orthogonal, so by (1)
\[
 \bigl\|T D^{-1}\bigr\|_{\mathrm{odd}} = \sup_{m \ge 1} \frac{|\tau_{2m + 1}|}{1 - \mu_{2m + 1}}\Bigl(\frac{2m}{2m + 2}\Bigr)^{\ell/2} \le \vartheta_*(n) < 1,
\]
and \((I - M)^{-1} = D^{-1}(I - T D^{-1})^{-1}\). For odd \(k\): \(1 - \mu_1 = \frac{2}{n + 1}\); if \(3 \le k < n\) then \(\mu_k < \frac{n^2 - 1}{(n + 1)^2} = \mu_1\); if \(k \ge n\) then \(\mu_k \le 0\). So \(\|D^{-1}\|_{\mathrm{odd}} = \frac{n + 1}{2}\) and \(\|(I - M)^{-1}\|_{\mathrm{odd}} \le \frac{n + 1}{2(1 - \vartheta_*(n))}\).

\emph{Even part.} Let \(\mathcal{H}_+^\ell := \overline{\operatorname{span}}\{\tilde{h}_{2m} : m \ge 1\}\). For \(m \ge 1\), \(\mu_{2m} \le \mu_2^+\) (if \(2m \ge n\) then \(\mu_{2m} \le 0\); if \(2 \le 2m < n\) then \(\alpha^{2m - 1}(n^2 - 4m^2) \le \alpha(n^2 - 4)\)). The compression \((I - M)_+\) of \(I - M\) to \(\mathcal{H}_+^\ell\) therefore satisfies \(\|(I - M)_+^{-1}\| \le \Upsilon_+(n)\) by the argument of the odd part. Let \((I - M)(u_0 \tilde{h}_0 + u_+) = v_0 \tilde{h}_0 + v_+\) with \(u_+, v_+ \in \mathcal{H}_+^\ell\). The component in \(\mathcal{H}_+^\ell\) gives \(u_+ = (I - M)_+^{-1} v_+\), and the component along \(\tilde{h}_0\) gives \(\frac{1}{n + 1} u_0 - 3^{-\ell/2}\tau_2 \ip{u_+}{\tilde{h}_2} = v_0\). Hence \(\|u_+\| \le \Upsilon_+(n)\|v_+\|\) and \(|u_0| \le (n + 1)|v_0| + a_{n, \ell}\|v_+\|\), that is,
\[
 |u_0|^2 + \|u_+\|^2 \le \bigl|B\,(|v_0|, \|v_+\|)^\top\bigr|^2, \qquad B = \begin{pmatrix} n + 1 & a_{n, \ell} \\ 0 & \Upsilon_+(n) \end{pmatrix}.
\]
The largest eigenvalue of \(B^\top B\) is \(\frac{1}{2}\bigl(S_{n, \ell} + \sqrt{S_{n, \ell}^2 - 4(n + 1)^2 \Upsilon_+(n)^2}\bigr)\), which gives \eqref{nu:eq:upsilon-def}.

(3) \((I - M)\tilde{h}_0 = \frac{1}{n + 1}\tilde{h}_0\) gives the lower bound. At \(n = 2\): \(\vartheta_*(2) = \frac{3}{8}\), \(\mu_2 = 0\), \(\tau_2 = 0\), so \(a_{2, \ell} = 0\), \(\Upsilon_+(2) = \frac{8}{5}\), the odd bound is \(\frac{12}{5}\) and the even bound is \(\max\{3, \frac{8}{5}\} = 3\).
\end{proof}

For \(n \ne 2\) the norm is strictly larger than \(n + 1\), because \(\tau_2 \ne 0\) and the constant mode is then not an eigenvector of the adjoint of \(I - M\). It is not known in closed form; numerical values are in Table~\ref{nu:tab:radii}.

\section{A Lipschitz estimate and local uniqueness}\label{nu:sec:contraction}

\subsection{The derivative of the equilibrium map}

Fix \(n \ge 1\). For \(g \in \mathcal{W}\) write \(X := X^* + g\) and \(\delta P_g(y) := P_X(y) - \lambda y\).

\begin{lemma}[decomposition of the derivative]\label{nu:lem:frechet-decomp}
Let \(g \in \mathcal{W}\) with \(\|g\|_{\mathcal{W}} \le r_0(n)\), where \(r_0(n)\) is defined in \eqref{nu:eq:r0}. For every \(h \in \mathcal{W}\) and every \(v\), \(t \mapsto \mathcal{E}(X + t h)(v)\) is differentiable at \(t = 0\), and its derivative \(D\mathcal{E}(X)[h](v)\) satisfies
\begin{equation}\label{nu:eq:DE-split}
 -\frac{1}{\sqrt{n}}\,D\mathcal{E}(X)[h](v) = (I - M) h(v) + \Delta_g^{(1)}(v)\,h(v) - \bigl(M_X - M_{X^*}\bigr)[h](v),
\end{equation}
where
\begin{align}
 \Delta_g^{(1)}(v) &:= \frac{n + 1}{\sqrt{n}}\,\E_u\bigl[\delta P_g'\bigl(n X(v) + u\bigr)\bigr] + \sqrt{n}\,X(v)\,\E_u\bigl[P_X''\bigl(n X(v) + u\bigr)\bigr], \label{nu:eq:Delta1}\\
 M_X[h](v) &:= \int_{\mathbb{R}} K_X(v, w)\,h(w)\,\gamma(dw), \label{nu:eq:MX}\\[2pt]
 K_X(v, w) &:= -\sqrt{n}\int_{\mathbb{R}} \Bigl(1 + X(v)\bigl(y - n X(v)\bigr)\Bigr)\bigl(w - P_X(y)\bigr)\bigl(y - n X(w)\bigr) \notag\\
 &\qquad\qquad\quad \times \frac{\varphi\bigl(y - n X(v)\bigr)\varphi\bigl(y - n X(w)\bigr)}{Z_X(y)}\,dy, \label{nu:eq:KX}
\end{align}
and \(M_{X^*} = M\). The right-hand side of \eqref{nu:eq:DE-split} defines a bounded operator on \(L^2(\gamma)\).
\end{lemma}

\begin{proof}
By \eqref{nu:eq:Eop-stein}, \(\mathcal{E}(X)(v) = v - \int P_X(y)\bigl[1 + X(v)(y - n X(v))\bigr]\varphi(y - n X(v))\,dy\). For \(X_t = X + t h\), differentiation of Bayes' rule under the integral (justified as in Lemma~\ref{nu:lem:bayes-smooth}, since \(h\) is bounded) gives
\[
 \psi_X[h](y) := \left.\frac{d}{dt}\right|_{t=0} P_{X + t h}(y) = n\int_{\mathbb{R}} \bigl(w - P_X(y)\bigr)\bigl(y - n X(w)\bigr) h(w)\,\mu_{X, y}(dw),
\]
and, with \(u = y - n X(v)\),
\[
 \left.\frac{d}{dt}\right|_{t=0} \Bigl\{\bigl[1 + X_t(v)(y - n X_t(v))\bigr]\varphi(y - n X_t(v))\Bigr\} = h(v)\bigl[(n + 1) u + n X(v)(u^2 - 1)\bigr]\varphi(u).
\]
In the term with \(h(v)\) insert \(P_X = \lambda y + \delta P_g\). Since \(\E_u[u(n X(v) + u)] = 1\), \(\E_u[(u^2 - 1)(n X(v) + u)] = 0\) and \((n + 1)\lambda = \sqrt{n}\), the part \(\lambda y\) contributes \(\sqrt{n}\,h(v)\). For the part \(\delta P_g\), integration by parts gives \(\E_u[u\,\delta P_g(y_0 + u)] = \E_u[\delta P_g'(y_0 + u)]\) and \(\E_u[(u^2 - 1)\delta P_g(y_0 + u)] = \E_u[P_X''(y_0 + u)]\); this is legitimate because \(\delta P_g'\) and \(P_X''\) are bounded (Lemma~\ref{nu:lem:B1B2}). This is \(\Delta_g^{(1)}\). In the remaining term, \(-n^{-1/2}\int [1 + X(v)(y - n X(v))]\psi_X[h](y)\varphi(y - n X(v))\,dy\), insert \(\mu_{X, y}(dw) = \varphi(y - n X(w))\gamma(dw)/Z_X(y)\) and apply Fubini's theorem to obtain \(M_X[h](v)\). At \(g = 0\) the computation is that of Theorem~\ref{bl:thm:rigid}, so \(M_{X^*} = M\). Boundedness on \(L^2(\gamma)\) follows from Theorem~\ref{nu:thm:hermite-bidiag} and Lemmas~\ref{nu:lem:B1B2} and~\ref{nu:lem:HS}.
\end{proof}

\subsection{Posterior bounds and perturbation constants}

For \(n \ge 1\) define
\begin{align}
 c_{\Phi, 1}(n) &:= (n + 1)(5.15 + 2 n), \qquad c_{\Phi, 2}(n) := (n + 1)(10.30 + 4 n), \label{nu:eq:cphi}\\
 r_0(n) &:= \min\Bigl\{ \frac{1}{20(n + 1)^{3/2}},\; \frac{n + 1}{4\,c_{\Phi, 2}(n)} \Bigr\}, \qquad a_n := \sqrt{n}\,(n + 4). \label{nu:eq:r0}
\end{align}
Write \(m_j := \E|Z|^j\) and \(M_j(c) := \E(|Z| + c)^j = \sum_{i=0}^j \binom{j}{i} c^{j - i} m_i\) for \(Z \sim \mathcal{N}(0, 1)\) and \(c \ge 0\). In this subsection \(g \in \mathcal{W}\), \(\|g\|_{\mathcal{W}} \le r_0 = r_0(n)\), \(X_\theta := X^* + \theta g\) for \(\theta \in [0, 1]\), and \(\mu_{\theta, y} := \mu_{X_\theta, y}\), with expectation \(\E_{\theta, y}\).

\begin{lemma}[posterior tilt]\label{nu:lem:subgaussian}
In the coordinate \(z := w - \lambda y\), the posterior \(\mu_{\theta, y}\) has density with respect to \(\mu_{0, y} = \mathcal{N}(0, \varsigma^2)\) given by
\begin{equation}\label{nu:eq:tilt-H}
 \frac{d\mu_{\theta, y}}{d\mu_{0, y}} = \frac{\exp H_\theta(y, z)}{\E_{0, y}[\exp H_\theta(y, z)]}, \qquad |H_\theta(y, z)| \le a_n \|g\|_{\mathcal{W}} |z| + \frac{n^2 \|g\|_{\mathcal{W}}^2}{2} \quad \text{for all } y, z .
\end{equation}
With \(c_n := a_n \varsigma r_0\) and \(\kappa_0(n) := \exp\bigl(n^2 r_0^2 + c_n \sqrt{2/\pi} + \tfrac{1}{2} c_n^2\bigr)\), for every \(j \ge 0\),
\begin{equation}\label{nu:eq:post-moments}
 \sup_{\theta \in [0, 1],\, y \in \mathbb{R}} \E_{\theta, y}\bigl[|z|^j\bigr] \le \varsigma^j\,\bar{\mu}_j(n), \qquad \bar{\mu}_j(n) := 2\,\kappa_0(n)\,M_j(c_n),
\end{equation}
and
\begin{equation}\label{nu:eq:Z-lower}
 Z_{X_\theta}(y) \ge \frac{1}{\sqrt{2\pi(n + 1)}}\exp\Bigl(-\frac{y^2}{2(n + 1)} - \frac{n r_0}{n + 1}|y| - c_Z(n)\Bigr), \qquad c_Z(n) := c_n\sqrt{\frac{2}{\pi}} + \frac{n^2 r_0^2}{2}.
\end{equation}
\end{lemma}

\begin{proof}
Since \(y - \sqrt{n}(\lambda y + z) = \frac{y}{n + 1} - \sqrt{n}\,z\),
\[
 -\frac{1}{2}\bigl(y - n X_\theta(\lambda y + z)\bigr)^2 + \frac{1}{2}\bigl(y - \sqrt{n}(\lambda y + z)\bigr)^2 = \frac{n\theta}{n + 1}\,y\,g(\lambda y) + H_\theta(y, z),
\]
with \(H_\theta(y, z) := \frac{n\theta}{n + 1}\,y\,\bigl(g(\lambda y + z) - g(\lambda y)\bigr) - n\sqrt{n}\,\theta\,z\,g(\lambda y + z) - \frac{1}{2} n^2 \theta^2 g(\lambda y + z)^2\). The term without \(z\) cancels in the density. Write \(r := \|g\|_{\mathcal{W}}\). If \(|\lambda y| \le 2|z|\), then \(|y|\,|g(\lambda y + z) - g(\lambda y)| \le \frac{2|z|}{\lambda}\cdot 2r\). If \(|\lambda y| > 2|z|\), then \(|\lambda y + \xi| \ge \frac{1}{2}|\lambda y|\) for \(\xi\) between \(0\) and \(z\), so \(|g'(\lambda y + \xi)| \le 2r/|\lambda y|\) and \(|y|\,|g(\lambda y + z) - g(\lambda y)| \le \frac{2}{\lambda} r|z|\). In both cases the first term of \(H_\theta\) is at most \(\frac{n}{n + 1}\cdot\frac{4}{\lambda} r|z| = 4\sqrt{n}\,r|z|\), and the other two are at most \(n\sqrt{n}\,r|z|\) and \(\frac{1}{2} n^2 r^2\). This is \eqref{nu:eq:tilt-H}.

By Jensen's inequality, \(\E_{0, y}[e^{H_\theta}] \ge \exp(\E_{0, y}[H_\theta]) \ge \exp(-a_n r \varsigma\sqrt{2/\pi} - \frac{1}{2} n^2 r^2)\). Multiplying by \(Z_{X^*}(y) e^{\frac{n\theta}{n + 1} y g(\lambda y)} \ge Z_{X^*}(y) e^{-\frac{n r_0}{n + 1}|y|}\), where \(Z_{X^*}\) is the \(\mathcal{N}(0, n + 1)\) density, gives \eqref{nu:eq:Z-lower}. For \eqref{nu:eq:post-moments} write \(z = \varsigma Z\) and use \(e^{c|Z|} \le e^{cZ} + e^{-cZ}\) and \(\E[|Z|^j e^{cZ}] = e^{c^2/2}\E|Z + c|^j \le e^{c^2/2} M_j(c)\) with \(c = a_n \varsigma r \le c_n\).
\end{proof}

\begin{lemma}[bounds on \(P_X'\) and \(P_X''\)]\label{nu:lem:B1B2}
Let \(X = X^* + g\) with \(\|g\|_{\mathcal{W}} \le r_0(n)\). With the constants \(B_1(n)\) and \(B_2(n)\) defined in \eqref{nu:eq:B1-def} and \eqref{nu:eq:B2-def},
\begin{equation}\label{nu:eq:B1B2}
 \sup_{y} \bigl|P_X'(y) - \lambda\bigr| \le B_1(n)\,\|g\|_{\mathcal{W}}, \qquad \sup_{y} \br{y}\,\bigl|P_X''(y)\bigr| \le B_2(n)\,\|g\|_{\mathcal{W}},
\end{equation}
and consequently
\begin{equation}\label{nu:eq:Lmult}
 \bigl\|\Delta_g^{(1)}\bigr\|_{\infty} \le L_{\mathrm{mult}}(n)\,\|g\|_{\mathcal{W}}, \qquad L_{\mathrm{mult}}(n) := \frac{n + 1}{\sqrt{n}}\,B_1(n) + \frac{1 + \sqrt{2/\pi}}{\sqrt{n}}\,B_2(n).
\end{equation}
\end{lemma}

\begin{proof}
Write \(r := \|g\|_{\mathcal{W}}\).

\emph{Step 1: \(B_1\).} By \eqref{nu:eq:PX-prime}, \(P_{X_\theta}'(y) = n\,\Cov_{\theta, y}\bigl(z,\; \beta z + \theta(g(\lambda y + z) - g(\lambda y))\bigr)\). The \(\theta\)-derivative of the log-likelihood is \(\frac{n}{n + 1} y g(\lambda y) + \mathcal{S}_\theta(y, z)\), where \(\mathcal{S}_\theta\) is the \(\theta\)-derivative of \(H_\theta\), and by the proof of Lemma~\ref{nu:lem:subgaussian}, \(|\mathcal{S}_\theta(y, z)| \le (a_n |z| + n^2 r_0)\,r\). Hence
\[
 \frac{d}{d\theta} P_{X_\theta}'(y) = n\,\Cov_{\theta, y}\bigl(z,\; g(\lambda y + z) - g(\lambda y)\bigr) + n\,\kappa_{3}\Bigl(z,\; \beta z + \theta\bigl(g(\lambda y + z) - g(\lambda y)\bigr),\; \mathcal{S}_\theta\Bigr),
\]
where \(\kappa_3(U, V, W) := \E[(U - \E U)(V - \E V)(W - \E W)]\) under \(\mu_{\theta, y}\). With \(|g(\lambda y + z) - g(\lambda y)| \le r|z|\), the Cauchy-Schwarz inequality, and \(|\kappa_3(U, V, W)| \le 8(\E|U|^3\,\E|V|^3\,\E|W|^3)^{1/3}\), Lemma~\ref{nu:lem:subgaussian} gives the first bound in \eqref{nu:eq:B1B2} with
\begin{equation}\label{nu:eq:B1-def}
 \begin{aligned}
 B_1(n) &:= n \varsigma^2 \bar{\mu}_2 + 8 n (\beta + r_0)\bigl(\varsigma^3 \bar{\mu}_3\bigr)^{2/3} w_3^{1/3}, \\
 w_3 &:= (a_n\varsigma)^3\bar{\mu}_3 + 3(a_n\varsigma)^2(n^2 r_0)\bar{\mu}_2 + 3(a_n\varsigma)(n^2 r_0)^2\bar{\mu}_1 + (n^2 r_0)^3 .
 \end{aligned}
\end{equation}

\emph{Step 2: pointwise decay.} Let \(R_g(w, z) := g(w + z) - g(w) - z g'(w)\). If \(|z| \le \frac{1}{2}|w|\), then \(\br{w + \xi} \ge \frac{1}{2}\br{w}\) for \(\xi\) between \(0\) and \(z\), so \(|g(w + z) - g(w)| \le \frac{2|z|}{\br{w}} r\), \(|R_g(w, z)| \le \frac{2 z^2}{\br{w}^2} r\) and \(|w R_g(w, z)| \le \frac{2 z^2}{\br{w}} r\). If \(|z| > \frac{1}{2}|w|\), then \(\br{w} < 1 + 2|z|\), \(|g(w + z) - g(w)| \le \min\{2, |z|\} r\), \(|R_g(w, z)| \le 2|z| r\) and \(|w R_g(w, z)| < 5|z| r\). Multiplying the second set of bounds by \((1 + 2|z|)/\br{w} > 1\) gives, in both cases,
\begin{equation}\label{nu:eq:Rg-decay}
 \begin{aligned}
 |g(w + z) - g(w)| &\le \frac{2|z| + 2 z^2}{\br{w}}\,r, \qquad |R_g(w, z)| \le \frac{2|z| + 4 z^2}{\br{w}}\,r, \\
 |w R_g(w, z)| &\le \frac{5|z| + 10 z^2}{\br{w}}\,r, \qquad |z|\,|g(w + z) - g(w)| \le \frac{2|z| + 4 z^2}{\br{w}}\,r,
 \end{aligned}
\end{equation}
and, since \(|g(w + z) - g(w)| \le r_0|z|\), also \((g(w + z) - g(w))^2 \le r_0\frac{2|z| + 4 z^2}{\br{w}}\,r\).

\emph{Step 3: centring.} Splitting \(g(\lambda y + z) - g(\lambda y) = z g'(\lambda y) + R_g(\lambda y, z)\) in \(H_1\) gives the log-density of \(z\) under \(\mu_{X, y}\) as
\[
 \mathrm{const}(y) - \frac{n + 1}{2} z^2 + \alpha_g(y)\,z + \Phi_g(y, z),
\]
where \(\alpha_g(y) := -n\sqrt{n}\,g(\lambda y) + n\bigl(\frac{y}{n + 1} - n g(\lambda y)\bigr) g'(\lambda y)\) and
\[
 \Phi_g(y, z) := n\Bigl(\frac{y}{n + 1} - n g(\lambda y)\Bigr) R_g(\lambda y, z) - n\sqrt{n}\,z\bigl(g(\lambda y + z) - g(\lambda y)\bigr) - \frac{n^2}{2}\bigl(g(\lambda y + z) - g(\lambda y)\bigr)^2 .
\]
From \(|y g'(\lambda y)| \le r/\lambda\), \(|\alpha_g(y)| \le c_\alpha(n)\,r\) with \(c_\alpha(n) := n\sqrt{n} + \sqrt{n}\,(n + 1) + n^2 r_0\). From \eqref{nu:eq:Rg-decay} at \(w = \lambda y\), \(\br{\lambda y} \ge \lambda\br{y}\) and \(3 n^{3/2} r_0 \le 0.15\),
\[
 |\Phi_g(y, z)| \le \frac{c_{\Phi, 1}(n)|z| + c_{\Phi, 2}(n) z^2}{\br{y}}\,r .
\]
Put \(m_g(y) := \alpha_g(y)/(n + 1)\), so that \(|m_g| \le \bar{m} := c_\alpha r_0/(n + 1) < \frac{1}{2}\), \(w_g(y) := \lambda y + m_g(y)\) and \(\zeta := z - m_g(y)\). Under \(\mu_{X, y}\) the law of \(\zeta\) has density \(e^{U}/\E_0[e^U]\) with respect to \(\gamma_{\varsigma^2} := \mathcal{N}(0, \varsigma^2)\) (expectation \(\E_0\)), where \(U(\zeta) := \Phi_g(y, m_g + \zeta) - \Phi_g(y, m_g)\) satisfies
\begin{gather*}
 |U(\zeta)| \le \bar{U}(\zeta) := \frac{r}{\br{y}}\bigl(d_0 + d_1|\zeta| + d_2\zeta^2\bigr), \\
 d_0 := 2(c_{\Phi, 1}\bar{m} + c_{\Phi, 2}\bar{m}^2),\qquad d_1 := c_{\Phi, 1} + 2 c_{\Phi, 2}\bar{m},\qquad d_2 := c_{\Phi, 2}.
\end{gather*}
Since \(d_2 r_0 \le \frac{n + 1}{4}\) by \eqref{nu:eq:r0}, the density of \(\gamma_{\varsigma^2}\) times \(e^{\bar{U}}\) is at most \(\sqrt{2}\,e^{d_0 r_0}e^{d_1 r_0|\zeta|}\) times the \(\mathcal{N}(0, \varsigma_{\mathrm{e}}^2)\) density, \(\varsigma_{\mathrm{e}} := \sqrt{2/(n + 1)}\). Hence, with \(c_{\mathrm{e}} := d_1 r_0\varsigma_{\mathrm{e}}\),
\[
 \E_0\bigl[|\zeta|^j e^{\bar{U}}\bigr] \le e_j := 2\sqrt{2}\,e^{d_0 r_0 + c_{\mathrm{e}}^2/2}\,\varsigma_{\mathrm{e}}^j\,M_j(c_{\mathrm{e}}).
\]
From \(\bigl|e^{U}/\E_0[e^U] - 1\bigr| \le e^{\E_0[\bar{U}]}\bigl(\bar{U} e^{\bar{U}} + \E_0[\bar{U} e^{\bar{U}}]\bigr)\) and \(\E_0[\bar U] \le r_0(d_0 + d_1\varsigma m_1 + d_2\varsigma^2)\),
\begin{equation}\label{nu:eq:rn-def}
 \begin{aligned}
 \E_0\Bigl[|\zeta|^j \Bigl|\frac{e^{U}}{\E_0[e^U]} - 1\Bigr|\Bigr] &\le \frac{r}{\br{y}}\,\eta_j, \\
 \eta_j &:= e^{r_0(d_0 + d_1 \varsigma m_1 + d_2 \varsigma^2)}\bigl(d_0 e_j + d_1 e_{j + 1} + d_2 e_{j + 2} + (d_0 e_0 + d_1 e_1 + d_2 e_2)\varsigma^j m_j\bigr).
 \end{aligned}
\end{equation}

\emph{Step 4: \(B_2\).} By \eqref{nu:eq:PX-prime2}, \(P_X''(y) = n^2 \E_{X, y}[\Psi]\) with \(\Psi := (\zeta - \bar{\zeta})\bigl(\beta(\zeta - \bar{\zeta}) + \delta g - \overline{\delta g}\bigr)^2\), \(\bar{\zeta} := \E_{X, y}[\zeta]\), \(\delta g := g(w_g + \zeta) - g(w_g)\), \(\overline{\delta g} := \E_{X, y}[\delta g]\). We have \(\br{y}/\br{w_g(y)} \le \sigma_w := 2/\lambda\) (if \(|\lambda y| > 2\bar{m}\) then \(|w_g| \ge \frac{1}{2}\lambda|y|\); otherwise \(\br{y} \le 1 + 1/\lambda\)). Moreover \(|\bar{\zeta}| \le \eta_1 r/\br{y}\), \(\E_{X, y}|\zeta| \le \zeta_1 := \varsigma\bar{\mu}_1 + \bar{m}\), \(\E_{X, y}[\zeta^2] \le \zeta_2 := 2(\varsigma^2\bar{\mu}_2 + \bar{m}^2)\), and \(|\overline{\delta g}| \le \sigma_w(2\zeta_1 + 2\zeta_2)\,r/\br{y}\) by \eqref{nu:eq:Rg-decay}. Put \(b_n := \beta\eta_1 + \sigma_w(2\zeta_1 + 2\zeta_2)\) and \(\Psi_0 := \zeta(\beta\zeta + \delta g)^2\). Then \(|\E_{X, y}\Psi| \le |(\E_{X, y} - \E_0)\Psi| + |\E_0\Psi_0| + \E_0|\Psi - \Psi_0|\), and the three terms are bounded as follows.
\begin{itemize}
\item \(|\Psi| \le (\beta + r_0)^2(|\zeta| + \zeta_1)^3 \le 4(\beta + r_0)^2(|\zeta|^3 + \zeta_1^3)\), so by \eqref{nu:eq:rn-def} the first term is at most \(T_1\,r/\br{y}\) with \(T_1 := 4(\beta + r_0)^2(\eta_3 + \zeta_1^3\eta_0)\).
\item Since \(\E_0[\zeta^3] = 0\), \(\E_0[\Psi_0] = 2\beta\,\E_0[\zeta^2 R_g(w_g, \zeta)] + \E_0[\zeta\,(\delta g)^2]\), which by \eqref{nu:eq:Rg-decay} is at most \(T_2\,r/\br{y}\) in modulus, with \(T_2 := \sigma_w\bigl[2\beta(2\varsigma^3 m_3 + 4\varsigma^4 m_4) + r_0(2\varsigma^3 m_3 + 2\varsigma^4 m_4)\bigr]\).
\item With \(A = \zeta - \bar{\zeta}\), \(A_0 = \zeta\), \(B_0 = \beta\zeta + \delta g\) and \(B = B_0 - (\beta\bar{\zeta} + \overline{\delta g})\), the identity \(A B^2 - A_0 B_0^2 = (A - A_0) B^2 + A_0 (B - B_0)(B + B_0)\), \(|B_0| \le (\beta + r_0)|\zeta|\) and \(|B - B_0| \le b_n r/\br{y} \le b_n r_0\) give the bound \(T_3\,r/\br{y}\) for the third term, with \(T_3 := \eta_1\bigl[2(\beta + r_0)^2\varsigma^2 + 2 r_0^2 b_n^2\bigr] + b_n\bigl[2(\beta + r_0)\varsigma^2 + r_0 b_n\varsigma m_1\bigr]\).
\end{itemize}
This proves the second bound in \eqref{nu:eq:B1B2} with
\begin{equation}\label{nu:eq:B2-def}
 B_2(n) := n^2\,(T_1 + T_2 + T_3).
\end{equation}
Finally, in \eqref{nu:eq:Delta1} put \(y_0 = n X(v)\). Since \(\sqrt{n}\,|X(v)| = |y_0|/\sqrt{n} \le (1 + |u|)\br{y_0 + u}/\sqrt{n}\) and \(\E_u[1 + |u|] = 1 + \sqrt{2/\pi}\), \eqref{nu:eq:Lmult} follows.
\end{proof}

\begin{lemma}[Hilbert-Schmidt bound]\label{nu:lem:HS}
Let \(X = X^* + g\) with \(\|g\|_{\mathcal{W}} \le r_0(n)\). With the constant \(B_{\HS}(n) < \infty\) defined in \eqref{nu:eq:BHS-def},
\begin{equation}\label{nu:eq:BHS}
 \bigl\|M_X - M_{X^*}\bigr\|_{L^2(\gamma) \to L^2(\gamma)} \le \bigl\|M_X - M_{X^*}\bigr\|_{\HS(L^2(\gamma))} \le B_{\HS}(n)\,\|g\|_{\mathcal{W}}.
\end{equation}
\end{lemma}

\begin{proof}
Write \(r := \|g\|_{\mathcal{W}}\) and \(K_\theta := K_{X_\theta}\). By Minkowski's integral inequality,
\[
 \bigl\|M_X - M_{X^*}\bigr\|_{\HS} \le \sup_{\theta \in [0, 1]} \biggl(\iint \bigl|\partial_\theta K_\theta(v, w)\bigr|^2 \varphi(v)\varphi(w)\,dv\,dw\biggr)^{1/2}.
\]
\emph{The Gaussian weight.} With \(y_*(v, w) := \frac{\sqrt{n}\,(n + 1)}{2n + 1}(v + w)\), completing the square in \(y\) gives
\begin{equation}\label{nu:eq:Q-sos}
 \begin{aligned}
 Q &:= \frac{1}{2}(y - \sqrt{n}\,v)^2 + \frac{1}{2}(y - \sqrt{n}\,w)^2 - \frac{y^2}{2(n + 1)} + \frac{v^2 + w^2}{4} \\
 &\;= \frac{2n + 1}{2(n + 1)}\,\tilde{y}^2 + \frac{2n + 1}{4}\,p^2 + \frac{1}{4(2n + 1)}\,q^2, \qquad \tilde{y} := y - y_*,\quad p := \frac{v - w}{\sqrt{2}},\quad q := \frac{v + w}{\sqrt{2}} .
 \end{aligned}
\end{equation}
Since \(|g| \le r_0\), \(\varphi(y - n X_\theta(v)) \le (2\pi)^{-1/2}\exp(-\frac{1}{2}(y - \sqrt{n}\,v)^2 + n r_0|y - \sqrt{n}\,v|)\), and likewise for \(w\); \(1/Z_{X_\theta}\) is bounded by \eqref{nu:eq:Z-lower}. In the coordinates \((\tilde{y}, p, q)\), \(|y - \sqrt{n}\,v| + |y - \sqrt{n}\,w| \le 2|\tilde{y}| + \sqrt{2n}\,|p| + \frac{\sqrt{2n}}{2n + 1}|q|\) and \(|y| \le |\tilde{y}| + \frac{\sqrt{2n}\,(n + 1)}{2n + 1}|q|\). Hence
\[
 \frac{\varphi(y - n X_\theta(v))\,\varphi(y - n X_\theta(w))}{Z_{X_\theta}(y)}\sqrt{\varphi(v)\varphi(w)} \le \frac{\sqrt{n + 1}}{2\pi}\,e^{c_Z}\exp\bigl(-Q + l_y|\tilde{y}| + l_p|p| + l_q|q|\bigr),
\]
with \(l_y := n r_0(2 + \frac{1}{n + 1})\), \(l_p := n r_0\sqrt{2n}\), \(l_q := \frac{2 n r_0\sqrt{2n}}{2n + 1}\). Using \(-\frac{a}{2}x^2 + l|x| \le \frac{l^2}{2a}\) on half of each square,
\begin{equation}\label{nu:eq:E-lin}
 \exp\bigl(-Q + l_y|\tilde{y}| + l_p|p| + l_q|q|\bigr) \le e^{E_{\mathrm{lin}}}\,e^{-Q/2}, \qquad E_{\mathrm{lin}} := \frac{(n + 1)\,l_y^2}{2n + 1} + \frac{2\,l_p^2}{2n + 1} + 2(2n + 1)\,l_q^2 .
\end{equation}
\emph{The amplitude.} Put \(a_v := |y - \sqrt{n}\,v| + n r_0\), \(a_w := |y - \sqrt{n}\,w| + n r_0\), \(\xi_v := |v|/\sqrt{n} + r_0\), and
\[
 F_1 := 1 + \xi_v a_v, \qquad F_2 := |w - \lambda y| + \varsigma\bar{\mu}_1, \qquad F_3 := a_w .
\]
These bound the three factors \(1 + X_\theta(v)(y - n X_\theta(v))\), \(w - P_{X_\theta}(y)\) and \(y - n X_\theta(w)\) of \eqref{nu:eq:KX} in modulus, the second by Lemma~\ref{nu:lem:subgaussian}. Their \(\theta\)-derivatives are bounded by \((a_v + n\xi_v)\,r\), \(D_P\,r\) and \(n\,r\), where
\[
 \bigl|\partial_\theta P_{X_\theta}(y)\bigr| = \bigl|\Cov_{\theta, y}(z, \mathcal{S}_\theta)\bigr| \le D_P\,r, \qquad D_P := \bigl(\varsigma^2\bar{\mu}_2\bigr)^{1/2}\bigl(a_n^2\varsigma^2\bar{\mu}_2 + 2 a_n n^2 r_0\,\varsigma\bar{\mu}_1 + n^4 r_0^2\bigr)^{1/2}
\]
by the Cauchy-Schwarz inequality. The logarithmic \(\theta\)-derivative of \(\varphi(y - n X_\theta(v))\varphi(y - n X_\theta(w))\) is bounded by \(n(a_v + a_w)\,r\), and \(|\partial_\theta\log Z_{X_\theta}(y)| = |\E_{\theta, y}[\frac{n}{n + 1} y g(\lambda y) + \mathcal{S}_\theta]| \le D_Z\,r\) with \(D_Z := \frac{n}{n + 1}|y| + a_n\varsigma\bar{\mu}_1 + n^2 r_0\). By the product rule,
\[
 \bigl|\partial_\theta K_\theta(v, w)\bigr|\sqrt{\varphi(v)\varphi(w)} \le r\,\frac{\sqrt{n(n + 1)}}{2\pi}\,e^{c_Z + E_{\mathrm{lin}}}\int_{\mathbb{R}} \mathcal{A}\,e^{-Q/2}\,dy,
\]
\[
 \mathcal{A} := (a_v + n\xi_v) F_2 F_3 + F_1 D_P F_3 + n F_1 F_2 + F_1 F_2 F_3\bigl(n(a_v + a_w) + D_Z\bigr).
\]
The function \(\mathcal{A}\) grows polynomially and \(Q\) is a positive definite quadratic form in \((\tilde{y}, p, q)\), so
\begin{equation}\label{nu:eq:BHS-def}
 B_{\HS}(n) := \frac{\sqrt{n(n + 1)}}{2\pi}\,e^{c_Z + E_{\mathrm{lin}}}\biggl(\iint\Bigl(\int_{\mathbb{R}} \mathcal{A}\,e^{-Q/2}\,dy\Bigr)^2 dp\,dq\biggr)^{1/2} < \infty
\end{equation}
and \eqref{nu:eq:BHS} holds (the Jacobian of \((v, w) \mapsto (p, q)\) is one).
\end{proof}

\subsection{The uniqueness theorem}

Define, for \(g \in \mathcal{W}\),
\begin{equation}\label{nu:eq:Phi-def}
 \Phi(g) := g + \frac{1}{\sqrt{n}}\,(I - M)^{-1}\mathcal{E}(X^* + g) \in L^2(\gamma),
\end{equation}
the Newton map with the derivative frozen at \(X^*\). Then \(\Phi(0) = 0\), and \(\Phi(g) = g\) if and only if \(\mathcal{E}(X^* + g) = 0\).

\begin{theorem}[Lipschitz estimate and local uniqueness]\label{nu:thm:main}
Fix \(n \ge 1\). Let \(L_*(n) := L_{\mathrm{mult}}(n) + B_{\HS}(n)\), let \(\Upsilon_0(n)\) be the bound of Theorem~\ref{nu:thm:upsilon} for \(\ell = 0\), and put
\begin{equation}\label{nu:eq:radii}
 r_{\mathrm{contr}}(n) := \min\Bigl\{ r_0(n),\; \frac{1}{\Upsilon_0(n)\,L_*(n)} \Bigr\}, \qquad r_{\mathrm{uniq}}(n) := \min\Bigl\{ r_0(n),\; \frac{2}{\Upsilon_0(n)\,L_*(n)} \Bigr\}.
\end{equation}
Both radii are positive.
\begin{enumerate}
\item For \(r \in (0, r_{\mathrm{contr}}(n))\) and \(g_1, g_2 \in \mathcal{W}\) with \(\|g_i\|_{\mathcal{W}} \le r\),
\begin{equation}\label{nu:eq:contraction}
 \bigl\|\Phi(g_1) - \Phi(g_2)\bigr\|_{L^2(\gamma)} \le \kappa_n(r)\,\|g_1 - g_2\|_{L^2(\gamma)}, \qquad \kappa_n(r) := \Upsilon_0(n)\,L_*(n)\,r < 1,
\end{equation}
and
\begin{equation}\label{nu:eq:inv-stability}
 \|g_1 - g_2\|_{L^2(\gamma)} \le \frac{\Upsilon_0(n)}{\sqrt{n}\,\bigl(1 - \kappa_n(r)\bigr)}\,\bigl\|\mathcal{E}(X^* + g_1) - \mathcal{E}(X^* + g_2)\bigr\|_{L^2(\gamma)}.
\end{equation}
\item If \(X = X^* + g\) is a symmetric pure-strategy equilibrium with \(g \in \mathcal{W}\) and \(\|g\|_{\mathcal{W}} < r_{\mathrm{uniq}}(n)\), then \(g = 0\). In physical units \((\Sigma_0, s^2)\): \(\tilde{X}^*(v) = s v/\sqrt{n\Sigma_0}\) is the only symmetric pure-strategy equilibrium \(\tilde{X}\) for which \(\hat{v} \mapsto s^{-1}(\tilde{X} - \tilde{X}^*)(\sqrt{\Sigma_0}\,\hat{v})\) has \(\mathcal{W}\)-norm below \(r_{\mathrm{uniq}}(n)\).
\end{enumerate}
\end{theorem}

\begin{proof}
(1) Let \(g_t := (1 - t) g_2 + t g_1\), so \(\|g_t\|_{\mathcal{W}} \le r \le r_0(n)\), and put \(\Delta_{g}[h] := (M_{X^* + g} - M_{X^*})[h] - \Delta_{g}^{(1)} h\). By Lemmas~\ref{nu:lem:B1B2} and~\ref{nu:lem:HS},
\begin{equation}\label{nu:eq:Delta-bound}
 \bigl\|\Delta_{g_t}\bigr\|_{L^2(\gamma) \to L^2(\gamma)} \le L_*(n)\,\|g_t\|_{\mathcal{W}}.
\end{equation}
For every \(v\) the function \(t \mapsto \mathcal{E}(X^* + g_t)(v)\) is continuously differentiable with derivative \(D\mathcal{E}(X^* + g_t)[g_1 - g_2](v)\) (Lemma~\ref{nu:lem:frechet-decomp}, the bounds of this section being uniform in \(t\)). Integration over \(t \in [0, 1]\) gives
\[
 \frac{1}{\sqrt{n}}\bigl(\mathcal{E}(X^* + g_1) - \mathcal{E}(X^* + g_2)\bigr) = -(I - M)(g_1 - g_2) + \int_0^1 \Delta_{g_t}[g_1 - g_2]\,dt ,
\]
hence \(\Phi(g_1) - \Phi(g_2) = \int_0^1 (I - M)^{-1}\Delta_{g_t}[g_1 - g_2]\,dt\). Theorem~\ref{nu:thm:upsilon} and \eqref{nu:eq:Delta-bound} give \eqref{nu:eq:contraction}. Then \(\|g_1 - g_2\| \le \|(g_1 - g_2) - (\Phi(g_1) - \Phi(g_2))\| + \kappa_n(r)\|g_1 - g_2\|\) in \(L^2(\gamma)\), and \((g_1 - g_2) - (\Phi(g_1) - \Phi(g_2)) = -n^{-1/2}(I - M)^{-1}(\mathcal{E}(X^* + g_1) - \mathcal{E}(X^* + g_2))\) gives \eqref{nu:eq:inv-stability}.

(2) Since \(X\) is continuous, Lemma~\ref{nu:lem:bayes-smooth} gives \(\mathcal{E}(X^* + g) = 0\) everywhere. With \(g_1 = g\), \(g_2 = 0\) and \(r := \|g\|_{\mathcal{W}}\), the identity above reads \(g = \int_0^1 (I - M)^{-1}\Delta_{t g}[g]\,dt\), and \(\|t g\|_{\mathcal{W}} = t r\), so
\[
 \|g\|_{L^2(\gamma)} \le \Upsilon_0(n)\,L_*(n)\Bigl(\int_0^1 t\,dt\Bigr) r\,\|g\|_{L^2(\gamma)} = \tfrac{1}{2}\,\Upsilon_0(n)\,L_*(n)\,r\,\|g\|_{L^2(\gamma)} .
\]
Since \(\frac{1}{2}\Upsilon_0(n) L_*(n)\,r < 1\), \(\|g\|_{L^2(\gamma)} = 0\), and \(g = 0\) by continuity. The statement in physical units is the change of variables of Section~\ref{nu:sec:setting}.
\end{proof}

\begin{remark}[reading of Theorem~\ref{nu:thm:main}]\label{nu:rem:main}
(a) The estimate \eqref{nu:eq:contraction} is in the \(L^2(\gamma)\) norm, on a ball of the stronger norm \(\|\cdot\|_{\mathcal{W}}\). That ball is not closed in \(L^2(\gamma)\) and \(\Phi\) is not shown to map it into itself, so the theorem is not a fixed-point construction. None is needed, since the fixed point \(g = 0\) is known; what \eqref{nu:eq:contraction} and \eqref{nu:eq:inv-stability} give is injectivity of \(\mathcal{E}\) on the ball, with a stability constant.

(b) The neighbourhood is small and specific. The radius is of order \(10^{-6}\) (Table~\ref{nu:tab:radii}) because \(L_*(n)\) is of order \(10^4\) to \(10^5\) (\(3.1\times 10^5\) at \(n = 1\), \(3.6\times 10^4\) at \(n = 10\)); the constants were chosen to be explicit and are far from sharp. Theorem~\ref{mr:thm:radii} enlarges the ball of uniqueness, in the same norm, to radius \(0.10\) for \(n = 1\) and \(0.045\) for \(n = 2\) (Table~\ref{mr:tab:radii}), by an estimate at the single point \(X^*\) that is computer-assisted and does not give \eqref{nu:eq:contraction}. Membership in the ball requires \(g\) bounded with \(g' = O(1/|w|)\) and \(g'' = O(1/w^2)\). Perturbations that grow at infinity, in particular the polynomial perturbations of Theorem~\ref{bl:thm:rigid} and changes of the slope \(\beta\), are outside \(\mathcal{W}\); for the slope see Remark~\ref{nu:cor:affine-ext}. Asymmetric and mixed profiles are not covered.

(c) The theorem does not use Theorem~\ref{bl:thm:rigid} beyond the definition of \(M\), and it implies the conclusion of that theorem for the directions \(g \in \mathcal{W}\): no curve of symmetric equilibria \(X^* + \varepsilon g + o(\varepsilon)\) in \(\mathcal{W}\) passes through \(X^*\).
\end{remark}

\begin{remark}[affine directions: an outline, not a theorem]\label{nu:cor:affine-ext}
Let \(\tilde{g} = b\,\id + g \in \widetilde{\mathcal{W}}\). The strategy \(X_b := (\beta + b)\,\id\) again produces a Gaussian posterior, and the computation of Theorem~\ref{nu:thm:hermite-bidiag} at slope \(\beta + b\) shows that \(M_{X_b}\) has the same two-band form, with entries that are smooth in \(b\) (the cancellation of the \(\mathrm{He}_{k - 2}\) terms in \(\psi\) holds at every slope; a numerical check at slope \(1.2\beta\) confirms the two-band form to \(10^{-15}\)). Lemmas~\ref{nu:lem:subgaussian} to~\ref{nu:lem:HS} can be repeated around \(X_b\) in place of \(X^*\), with constants that depend continuously on \(b\) for \(|b| \le \beta/4\). This would give a radius \(\tilde{r}(n) > 0\) such that \(X^*\) is the only symmetric pure-strategy equilibrium \(X^* + \tilde{g}\) with \(|b| + \|g\|_{\mathcal{W}} < \tilde{r}(n)\). We have not written out these constants, and the statement is not used elsewhere in the book.
\end{remark}

\section{The dynamic game: restricted statements and a discussion}\label{nu:sec:dynamic}

This section concerns the dynamic model of Chapter~\ref{sec:strategic}: auctions at \(t = 1, 2, \dots\), noise \(u_t \sim \mathcal{N}(0, s^2)\) with \(s^2 = \sigma^2\Delta\), survival probability \(q = e^{-\nu\Delta}\) per auction, and \(n\) insiders who know \(v \sim \mathcal{N}(0, \Sigma_0)\). Theorem~\ref{thm:law3-affine} proves uniqueness among affine Markov strategies. The method of Section~\ref{nu:sec:contraction} does not extend to this game; the reasons are discussed in Remark~\ref{nu:prop:obstructions}. Two statements are proved in this section under restrictive hypotheses: Proposition~\ref{nu:thm:levy-cramer}, for every \(n \ge 1\), and Proposition~\ref{nu:thm:ct-unique}, for one insider in continuous time. For one insider both are extended in Sections~\ref{dn:sec:overview} to~\ref{dn:sec:numerics}: Theorem~\ref{dn:thm:unique} removes the bound on the impact and the transversality hypothesis of Proposition~\ref{nu:thm:ct-unique}, and Theorems~\ref{dn:thm:condaffine} and~\ref{dn:thm:psiaffine} and Corollary~\ref{dn:cor:gap} treat three discrete-time classes in which the posterior is not assumed to be a location family. For \(n \ge 2\) Proposition~\ref{nu:thm:levy-cramer} and Theorem~\ref{thm:law3-affine} remain the only uniqueness statements for the dynamic game.

\subsection{Discrete time: equilibria with a history-independent pricing error}

\begin{proposition}[gap-Markov equilibria with independent residual are linear]\label{nu:thm:levy-cramer}
Let \(n \ge 1\), \(\Delta > 0\) and \(q \in (0, 1)\). Consider a profile in which the price is \(p_t = \E[v \mid y_1, \dots, y_t]\), \(p_0 = 0\), and
\begin{enumerate}
\item[(i)] all insiders use the same Borel strategy in the incoming gap, \(x_{i, t} = X_t(v - p_{t - 1})\), \(t \ge 1\);
\item[(ii)] for every \(t \ge 1\) the residual \(w_t := v - p_t\) is independent of the public history \((y_1, \dots, y_t)\).
\end{enumerate}
Then for every \(t \ge 1\) the residual \(w_t\) is Gaussian, \(X_t\) coincides Lebesgue-almost everywhere with an affine function, and \(p_t - p_{t - 1}\) is an affine function of \(y_t\). If, in addition, the profile is an equilibrium with admissible deviations and continuation values as in Assumption~A4, it is the linear equilibrium of Theorem~U.
\end{proposition}

\begin{proof}
Put \(w_0 := v\) and \(\Sigma_t := \Var(w_t)\). Suppose that \(w_{t - 1} \sim \mathcal{N}(0, \Sigma_{t - 1})\) with \(\Sigma_{t - 1} > 0\) is independent of \((y_1, \dots, y_{t - 1})\); this holds for \(t = 1\). Since \(y_t = n X_t(w_{t - 1}) + u_t\), the pair \((w_{t - 1}, y_t)\) is independent of the earlier history, so \(p_t - p_{t - 1} = \E[w_{t - 1} \mid y_t] =: \Lambda_t(y_t)\) and \(w_{t - 1} = \Lambda_t(y_t) + w_t\). By (ii) the two summands are independent, and their sum is Gaussian. By the theorem of \citet{cramer1936} both are Gaussian. Hence the conditional law of \(w_{t - 1}\) given \(y_t\) is \(\mathcal{N}(\Lambda_t(y_t), \Sigma_t)\). Here \(\Sigma_t > 0\), since the conditional law has the everywhere positive density
\[
 \pi_y(w) = \frac{1}{Z_t(y)}\exp\Bigl(-\frac{w^2}{2\Sigma_{t - 1}} - \frac{(y - n X_t(w))^2}{2 s^2}\Bigr).
\]
Both \(\pi_y(w)\) (with \(\Lambda_t(y) := \int w\,\pi_y(w)\,dw\) taken as the \(C^\infty\) Bayes version of Lemma~\ref{nu:lem:bayes-smooth}, after a change of units) and the \(\mathcal{N}(\Lambda_t(y), \Sigma_t)\) density are smooth in \(y\) for fixed \(w\), and they agree for almost every \((y, w)\), hence for almost every \(w\) and all \(y\). Taking logarithms and differentiating in \(y\),
\[
 \frac{n X_t(w) - y}{s^2} - \frac{Z_t'(y)}{Z_t(y)} = \frac{\Lambda_t'(y)}{\Sigma_t}\bigl(w - \Lambda_t(y)\bigr) \qquad \text{for almost every } w \text{ and all } y .
\]
If \(\Lambda_t'(y^*) \ne 0\) for some \(y^*\), this displays \(X_t\) as an affine function of \(w\). If \(\Lambda_t' \equiv 0\), it shows that \(X_t\) is almost everywhere constant. In both cases \(X_t\) is affine almost everywhere, \((w_{t - 1}, y_t)\) is jointly Gaussian, \(\Lambda_t\) is affine, and \(w_t \sim \mathcal{N}(0, \Sigma_t)\) is independent of \((y_1, \dots, y_t)\) by (ii). Induction on \(t\) gives the first statement. The profile then belongs to the affine Markov class of Section~\ref{sec:law3-affine}, and Theorem~\ref{thm:law3-affine} gives the second.
\end{proof}

Hypothesis (ii) says that the posterior of \(v\) given the public history is a location family in the price. The proposition converts this assumption into linearity; it says nothing about profiles in which the shape of the posterior depends on the history, which is the generic situation once a strategy is nonlinear. For \(n \ge 2\) the symmetry in (i) is used: the argument identifies only the aggregate order \(\sum_i X_{i, t}\) as affine. Replacing \(X_t\) by the affine function with which it coincides almost everywhere changes the strategy on a Lebesgue-null set of gaps, which has probability zero under the Gaussian law of \(w_{t - 1}\); the distribution of orders, the prices and the payoffs are unchanged, and this is the sense in which the profile is the linear equilibrium. For one insider, Corollary~\ref{dn:cor:gap} replaces hypothesis (ii) by the weaker requirement that the posterior be a function of a scalar public state, at the price of smoothness of the strategies and of a state rule; neither statement contains the other (Remark~\ref{dn:rem:expfam}).

\subsection{Why the static argument does not extend}

\begin{lemma}[a scalar sufficient statistic forces a one-parameter exponential family]\label{nu:lem:kpd}
Let \(n = 1\) and \(s^2 = \Sigma_0 = 1\). Let \(X_1 \in C^1(\mathbb{R})\), let \(P_1 \in C^1(\mathbb{R})\) with \(P_1' > 0\), and let \(X_2 = X_2(v, p_1)\) be \(C^2\) on \(\mathbb{R} \times P_1(\mathbb{R})\) with \(\partial_v X_2 \ne 0\) everywhere. Orders are \(y_1 = X_1(v) + u_1\) and \(y_2 = X_2(v, P_1(y_1)) + u_2\). Suppose there is \(T \in C^1(\mathbb{R}^2)\) with \(\partial_{y_2} T \ne 0\) such that the posterior law of \(v\) given \((y_1, y_2)\) depends on \((y_1, y_2)\) only through \(T(y_1, y_2)\). Then there are \(\psi \in C^2(\mathbb{R})\) with \(\psi' \ne 0\), constants \(a_1\), \(c_1\), \(a_2 \ne 0\) and a function \(c_2\) such that
\begin{equation}\label{nu:eq:exp-family}
 X_1(v) = a_1 \psi(v) + c_1, \qquad X_2(v, p_1) = a_2 \psi(v) + c_2(p_1).
\end{equation}
\end{lemma}

\begin{proof}
The logarithm of the posterior density with respect to \(\gamma\) is
\[
 \Lambda(v; y_1, y_2) = y_1 X_1(v) - \tfrac{1}{2} X_1(v)^2 + y_2 X_2(v, p_1) - \tfrac{1}{2} X_2(v, p_1)^2 - \ln Z(y_1, y_2), \qquad p_1 = P_1(y_1).
\]
By hypothesis, for all \(v, v'\) the difference \(\Lambda(v; \cdot) - \Lambda(v'; \cdot)\), which does not contain \(Z\) and is \(C^1\) in \((y_1, y_2)\), is constant along the level curves of \(T\); these are \(C^1\) graphs over \(y_1\). Hence \(\partial_{y_1}(\Lambda(v) - \Lambda(v')) = \chi\,\partial_{y_2}(\Lambda(v) - \Lambda(v'))\) with \(\chi := \partial_{y_1}T/\partial_{y_2}T\), and differentiating in \(v\),
\begin{equation}\label{nu:eq:kpd-1}
 X_1'(v) + y_2\,P_1'(y_1)\,\partial_{p_1}\partial_v X_2 - \tfrac{1}{2} P_1'(y_1)\,\partial_{p_1}\partial_v\bigl(X_2^2\bigr) = \chi(y_1, y_2)\,\partial_v X_2 .
\end{equation}
Subtracting \eqref{nu:eq:kpd-1} at two values \(y_2 \ne y_2'\) shows that \(\partial_{p_1}\partial_v X_2/\partial_v X_2\) does not depend on \(v\). Hence \(\partial_v X_2(v, p_1) = a(p_1)\psi'(v)\) with \(a > 0\) of class \(C^1\) and \(\psi := X_2(\cdot, p_1^0)\) for a fixed \(p_1^0\), so \(X_2 = a(p_1)\psi(v) + c(p_1)\). Inserting this in \eqref{nu:eq:kpd-1},
\[
 X_1'(v) = \psi'(v)\bigl[A(y_1)\,\psi(v) + B(y_1, y_2)\bigr], \qquad A(y_1) := 2 P_1'(y_1)\,a(p_1)\,a'(p_1) = \frac{d}{dy_1}\,a\bigl(P_1(y_1)\bigr)^2 .
\]
The left-hand side does not depend on \((y_1, y_2)\), \(\psi' \ne 0\) and \(\psi\) is not constant, so \(A\) and \(B\) are constants. Then \(a(P_1(y_1))^2 = A y_1 + \mathrm{const}\) is positive for all \(y_1 \in \mathbb{R}\), which forces \(A = 0\). Hence \(a \equiv a_2\) on \(P_1(\mathbb{R})\) and \(X_1' = B\psi'\).
\end{proof}

\begin{remark}[obstructions to a dynamic version of Theorem~\ref{nu:thm:main}]\label{nu:prop:obstructions}
The following points are discussion; only the displayed identities are proved.

(a) \emph{The state is not the price.} For a nonlinear gap-Markov strategy the posterior of \(v\) is not Gaussian, and the price \(p_t\) alone does not determine it. Lemma~\ref{nu:lem:kpd} makes this precise for two auctions: the posterior after the second auction is a function of one scalar statistic only if both strategies are affine in a common function \(\psi(v)\) with a coefficient that does not depend on the first price. This is the mechanism behind the classical characterization of families with a sufficient statistic of fixed dimension as exponential families. A sufficient statistic for the posterior is a natural sufficient condition for a price rule of the form \(p_3 = P_3(p_2, y_3)\) to be the exact conditional expectation. It is necessary when the order is affine in the value (Lemma~\ref{dn:lem:tweedie}); for orders that are nonlinear in the value necessity is open, and Section~\ref{dn:sec:obstruction} reduces it to an identifiability question. Proposition~\ref{dn:prop:expfam} extends Lemma~\ref{nu:lem:kpd} to all dates. A perturbation analysis around the linear equilibrium of the dynamic game therefore has to be carried out on a space of posterior laws, or with strategies that depend on the whole order history, and the operator \(M\) of Section~\ref{nu:sec:hermite} has no direct counterpart.

(b) \emph{An envelope identity.} Within the family \eqref{nu:eq:exp-family}, continued to later dates as \(X_t(v, S) = a_t\psi(v) + c_t(S)\) with statistic \(S_t = S_{t - 1} + a_t(y_t - c_t(S_{t - 1}))\) and price \(P_t(S_t)\), suppose that the value function \(V_t(v, S)\) is differentiable in \(S\) and the optimal order is interior. Subtracting the first-order condition from \(a_t\) times the envelope derivative gives
\begin{equation}\label{nu:eq:dyn-envelope}
 a_t\,\partial_S V_t(v, S) = \bigl(a_t c_t'(S) - 1\bigr)\,\E_{u_t}\Bigl[v - P_t\bigl(S + a_t^2 \psi(v) + a_t u_t\bigr)\Bigr].
\end{equation}
The identity is not used in this section. Lemma~\ref{dn:lem:E1} combines it with the first-order condition, and Theorems~\ref{dn:thm:condaffine} and~\ref{dn:thm:psiaffine} solve the resulting system in two subclasses.

(c) \emph{The concavity of one step vanishes with the auction interval.} In the linear equilibrium of Theorem~U with \(n = 1\) and \(r = r_1^*(q)\), in units \(s^2 = \Sigma_0 = 1\) at the first auction, \(\lambda_1 = \sqrt{r(1 - r)}\) and \(A_1 := \alpha_1\lambda_1 = \frac{2r - 1}{2r}\), and the one-step objective \(x(w - \lambda_1 x) + \alpha_1[(w - \lambda_1 x)^2 + \lambda_1^2]\) of the proof of Theorem~U has
\begin{equation}\label{nu:eq:soc-degen}
 -\partial_{xx}\Bigl\{x(w - \lambda_1 x) + \alpha_1\bigl[(w - \lambda_1 x)^2 + \lambda_1^2\bigr]\Bigr\} = 2\lambda_1(1 - A_1) = \sqrt{\frac{1 - r}{r}} = \sqrt{2\nu\Delta} + O\bigl((\nu\Delta)^{3/2}\bigr),
\end{equation}
because \(2r - 1 = e^{-\nu\Delta} r^{3/2}\) gives \(r = 1 - 2\nu\Delta + 10(\nu\Delta)^2 + O(\Delta^3)\). In the one-shot game the corresponding quantity is \(2\lambda = 2\sqrt{n}/(n + 1)\). An estimate that inverts the one-step second-order condition therefore loses a factor of order \(\Delta^{-1/2}\) per auction, and we do not expect a perturbation argument that proceeds auction by auction to be uniform in \(\Delta\). In the continuous-time limit the insider's problem is linear in the trading rate, and the argument of the next subsection replaces concavity by indifference.
\end{remark}

\subsection{Continuous time, one insider: uniqueness in a smooth Markov class}

In continuous time with one insider and an exponential announcement time, the linear equilibrium is the limit of the random-deadline model of \citet{caldenteystacchetti2010}, and \citet{cetin2018} constructs equilibria for general laws of the value, in a class of pricing rules that are functions of a signal diffusion driven by the order flow; uniqueness is not addressed there. The necessary conditions of \citet{back1992}, whose random-horizon counterparts are derived formally in \citet[Section~3]{cetin2018}, give a short uniqueness statement for a Gaussian value in a restricted class. The restrictions (i) to (iii) below are imposed on the equilibrium objects, not on primitives. Theorem~\ref{dn:thm:unique} proves the same conclusion without the two-sided bound in (i) and without (iii), which is derived there from optimality; the proposition is kept because its proof is short and its hypotheses are not literally contained in those of the theorem (Remark~\ref{dn:rem:compare}).

\begin{proposition}[uniqueness among smooth Markov pricing rules with exponentially bounded impact]\label{nu:thm:ct-unique}
Let \(v \sim \mathcal{N}(0, \Sigma_0)\) with \(\Sigma_0 > 0\), let the order flow be \(dY_t = \theta_t\,dt + \sigma\,dB_t\) with \(\sigma > 0\), and let the announcement time be exponential with rate \(\nu > 0\), independent of \((v, B)\). The insider chooses an adapted rate \(\theta\) with \(\E\int_0^t \theta_s^2\,ds < \infty\) for all \(t\) and earns \(\int_0^{L} (v - p_t)\theta_t\,dt\), where \(L\) is the announcement time. Suppose \((\theta, p)\) is an equilibrium, \(p_t = \E[v \mid \mathcal{F}_t^Y]\), such that
\begin{enumerate}
\item[(i)] \(dp_t = \mu_p(t, p_t)\,dt + \lambda(t, p_t)\,dY_t\), \(p_0 = 0\), with \(\mu_p \in C^{1, 2}\), \(\lambda \in C^{1, 3}\) on \([0, \infty) \times \mathbb{R}\) and \(\underline{\lambda}\,e^{-\nu t} \le \lambda(t, p) \le \overline{\lambda}\,e^{-\nu t}\) for constants \(0 < \underline{\lambda} \le \overline{\lambda}\);
\item[(ii)] for every \(v \in \mathbb{R}\) the insider's value function \(J(t, p; v)\) (the supremum of expected remaining profit, given survival to \(t\) and \(p_t = p\)) is finite, of class \(C^{1, 3}\), and satisfies the Hamilton-Jacobi-Bellman equation on \([0, \infty) \times \mathbb{R}\);
\item[(iii)] \(\lim_{t \to \infty} e^{-\nu t}\,\E[J(t, p_t; v)] = 0\) along the equilibrium path, the expectation being over \(v\) and the path.
\end{enumerate}
Then \(\mu_p \equiv 0\) and \(\lambda(t, p) = \frac{\sqrt{2\nu\Sigma_0}}{\sigma}\,e^{-\nu t}\) for all \((t, p)\).
\end{proposition}

\begin{proof}
\emph{Necessary conditions.} Fix \(v\). With \(dp_t = (\mu_p + \lambda\theta_t)\,dt + \sigma\lambda\,dB_t\) and killing at rate \(\nu\), the equation in (ii) is
\[
 J_t + \mu_p J_p + \sup_{\theta \in \mathbb{R}}\bigl\{(v - p + \lambda J_p)\theta\bigr\} + \tfrac{1}{2}\sigma^2\lambda^2 J_{pp} - \nu J = 0 .
\]
Finiteness forces
\begin{equation}\label{nu:eq:ct-hjb}
 J_p(t, p; v) = -\frac{v - p}{\lambda(t, p)}, \qquad J_t + \mu_p J_p + \tfrac{1}{2}\sigma^2\lambda^2 J_{pp} - \nu J = 0 .
\end{equation}
The first identity gives \(\lambda^2 J_{pp} = \lambda + (v - p)\lambda_p\). Differentiating the second in \(p\) and inserting the first,
\[
 \frac{\mu_p}{\lambda} + (v - p)\Bigl[\frac{\lambda_t}{\lambda^2} - \partial_p\Bigl(\frac{\mu_p}{\lambda}\Bigr) + \tfrac{1}{2}\sigma^2\lambda_{pp} + \frac{\nu}{\lambda}\Bigr] = 0 \qquad \text{for all } (t, p, v).
\]
At \(v = p\) this gives \(\mu_p \equiv 0\), and then
\begin{equation}\label{nu:eq:cetin-pde}
 \lambda_t + \tfrac{1}{2}\sigma^2\lambda^2\lambda_{pp} + \nu\lambda = 0 .
\end{equation}
With \(\tilde{\lambda} := e^{\nu t}\lambda \in [\underline{\lambda}, \overline{\lambda}]\), \eqref{nu:eq:cetin-pde} reads \(\tilde{\lambda}_t + \frac{1}{2}\sigma^2 e^{-2\nu t}\tilde{\lambda}^2\tilde{\lambda}_{pp} = 0\). For \(\nu = 0\), \eqref{nu:eq:cetin-pde} is equivalent to the heat equation for the pricing rule in \citet{back1992}.

\emph{The price is a function of a Gaussian martingale.} Let \(dY_t = \hat{\theta}_t\,dt + \sigma\,d\hat{B}_t\) be the innovation representation, with \(\hat{\theta}_t = \E[\theta_t \mid \mathcal{F}_t^Y]\) and \(\hat{B}\) an \(\mathcal{F}^Y\)-Brownian motion. Since \(p\) is an \(\mathcal{F}^Y\)-martingale, \(\mu_p \equiv 0\) and \(\lambda > 0\), we get \(\hat{\theta} = 0\) and \(dp_t = \sigma e^{-\nu t}\tilde{\lambda}(t, p_t)\,d\hat{B}_t\). Define \(G(t, p) := \int_0^p \tilde{\lambda}(t, x)^{-1}\,dx\), a \(C^{1,2}\) function that is a diffeomorphism of \(\mathbb{R}\) in \(p\). Then \(G_p = 1/\tilde{\lambda}\), \(G_{pp} = -\tilde{\lambda}_p/\tilde{\lambda}^2\), and by the equation for \(\tilde{\lambda}\),
\[
 G_t(t, p) = -\int_0^p \frac{\tilde{\lambda}_t}{\tilde{\lambda}^2}\,dx = \tfrac{1}{2}\sigma^2 e^{-2\nu t}\bigl(\tilde{\lambda}_p(t, p) - \tilde{\lambda}_p(t, 0)\bigr).
\]
It\^o's formula gives \(dG(t, p_t) = -\frac{1}{2}\sigma^2 e^{-2\nu t}\tilde{\lambda}_p(t, 0)\,dt + \sigma e^{-\nu t}\,d\hat{B}_t\). Hence, with \(\Xi_t := \int_0^t \sigma e^{-\nu x}\,d\hat{B}_x\) and a deterministic function \(c(t)\), \(G(t, p_t) = \Xi_t - c(t)\), that is, \(p_t = H(t, \Xi_t)\), where \(H(t, \cdot)\) is increasing with \(\underline{\lambda} \le H_z \le \overline{\lambda}\).

\emph{Transversality.} \(J \ge 0\), since not trading is admissible. By \eqref{nu:eq:ct-hjb}, \(J(t, \cdot\,; v)\) is minimal at \(p = v\), so
\[
 e^{-\nu t} J(t, p; v) \ge e^{-\nu t}\bigl(J(t, p; v) - J(t, v; v)\bigr) = \int_p^v \frac{v - x}{\tilde{\lambda}(t, x)}\,dx \ge \frac{(v - p)^2}{2\overline{\lambda}} .
\]
By (iii), \(\E[(v - p_t)^2] \to 0\).

\emph{Identification.} \(\Xi_t \to \Xi_\infty \sim \mathcal{N}(0, \frac{\sigma^2}{2\nu})\) almost surely and in \(L^2\). Since \(\E[p_t] = 0\), \(|H(t, 0)| = |\E[H(t, 0) - H(t, \Xi_t)]| \le \overline{\lambda}\,\E|\Xi_t|\) is bounded, and the functions \(H(t, \cdot)\) are uniformly Lipschitz. By the Arzel\`a-Ascoli theorem there are \(t_m \to \infty\) with \(H(t_m, \cdot) \to H_\infty\) locally uniformly, \(H_\infty\) increasing, and, along a further subsequence, \(v = \lim_m H(t_m, \Xi_{t_m}) = H_\infty(\Xi_\infty)\) almost surely. The only increasing map that carries \(\mathcal{N}(0, \frac{\sigma^2}{2\nu})\) to \(\mathcal{N}(0, \Sigma_0)\) is linear, so \(v = \frac{\sqrt{2\nu\Sigma_0}}{\sigma}\,\Xi_\infty\). Since \(\Xi\) is an \(L^2\)-bounded \(\mathcal{F}^Y\)-martingale,
\[
 p_t = \E[v \mid \mathcal{F}_t^Y] = \frac{\sqrt{2\nu\Sigma_0}}{\sigma}\,\Xi_t, \qquad dp_t = \frac{\sqrt{2\nu\Sigma_0}}{\sigma}\,e^{-\nu t}\,\sigma\,d\hat{B}_t .
\]
Comparing with \(dp_t = \sigma\lambda(t, p_t)\,d\hat{B}_t\) gives \(\lambda(t, p_t) = \frac{\sqrt{2\nu\Sigma_0}}{\sigma}e^{-\nu t}\) for almost every \(t\), almost surely. For \(t > 0\) the law of \(p_t\) is a nondegenerate Gaussian and \(\lambda\) is continuous, so the identity holds for all \((t, p)\).
\end{proof}

\begin{remark}[scope of Proposition~\ref{nu:thm:ct-unique}]\label{nu:rem:ct}
The limit of the linear equilibrium of Theorem~U as \(\Delta \downarrow 0\) has \(\lambda_t = \frac{\sqrt{2\nu\Sigma_0}}{\sigma}e^{-\nu t}\), which satisfies (i). The function \(J(t, p; v) = \frac{(v - p)^2}{2\lambda_t} + \frac{\sigma^2\lambda_t}{4\nu}\) solves \eqref{nu:eq:ct-hjb} for this \(\lambda\) and satisfies (iii), and its prior mean at \(t = 0\), \(p = 0\) is \(G_{\max}\); the class of the proposition is therefore not empty, since this \(J\) is the value function over strategies with integrable gains (Lemma~\ref{dn:lem:linear}). The proposition does not cover pricing rules that depend on the path of the order flow, rules whose impact is not comparable to \(e^{-\nu t}\) uniformly in the price, or equilibria in which the value function is not a classical solution; condition (iii) by itself forces the price to converge to the value on survival. The second restriction and condition (iii) are removed by Theorem~\ref{dn:thm:unique}; the first and the third remain, there as here. Whether an equilibrium with a path-dependent pricing rule or a non-classical value function exists is not decided. The derivation of \eqref{nu:eq:ct-hjb} and \eqref{nu:eq:cetin-pde} follows \citet{back1992} and \citet{cetin2018}; the step from \eqref{nu:eq:cetin-pde} to the conclusion, by the transformation \(G\) and monotone transport, is the content of the proposition. We have not searched the literature exhaustively for this statement. It concerns one insider, and nothing is claimed for \(n \ge 2\).
\end{remark}

\section{Constants, numerical evaluation and open problems}\label{nu:sec:numerics}

Table~\ref{nu:tab:radii} lists numerical values of \(\|(I - M)^{-1}\|\) on \(L^2(\gamma)\) and \(\mathcal{H}^2(\gamma)\) (largest singular value of the inverse of the truncation of \eqref{nu:eq:M-hermite} to \(400\) Hermite modes; the values at \(200\) modes agree to the digits shown), the bounds \(\Upsilon_0(n)\) and \(\Upsilon_2(n)\) of Theorem~\ref{nu:thm:upsilon}, and the constants and radii of Theorem~\ref{nu:thm:main}. The constants \(B_1\), \(B_2\) and \(L_{\mathrm{mult}}\) are closed-form expressions, \eqref{nu:eq:B1-def}, \eqref{nu:eq:B2-def} and \eqref{nu:eq:Lmult}. The integral in \eqref{nu:eq:BHS-def} is evaluated by Gauss-Hermite quadrature with \(140\) nodes per variable; the integrand contains absolute values, so the quadrature is not exact, and the values at \(60\) and \(140\) nodes differ by less than \(0.04\%\). All evaluations are in double precision and not in interval arithmetic. In the table \(L_{\mathrm{mult}}\) and \(B_{\HS}\) are rounded up and the radii are rounded down. The larger radii of Theorem~\ref{mr:thm:radii} and their constants are in Table~\ref{mr:tab:radii}; the present table belongs to the two-point estimate of Theorem~\ref{nu:thm:main}.

\begin{table}[!htbp]\centering\small
\caption{Norm of \((I - M)^{-1}\), the bounds of Theorem~\ref{nu:thm:upsilon}, and the constants and radii of Theorem~\ref{nu:thm:main} (normalized units).}\label{nu:tab:radii}
\resizebox{\textwidth}{!}{%
\begin{tabular}{rrrrrrrrr}
\toprule
\(n\) & \(\|(I - M)^{-1}\|_{L^2}\) & \(\Upsilon_0(n)\) & \(\|(I - M)^{-1}\|_{\mathcal{H}^2}\) & \(\Upsilon_2(n)\) & \(L_{\mathrm{mult}}(n)\) & \(B_{\HS}(n)\) & \(r_{\mathrm{contr}}(n)\) & \(r_{\mathrm{uniq}}(n)\) \\
\midrule
1  & 2.020149 & 2.168497 & 2.002164 & 2.023576 & \(3.084\times 10^5\) & \(4.88\times 10^2\) & \(1.49\times 10^{-6}\) & \(2.98\times 10^{-6}\) \\
2  & 3.000000 & 3.000000 & 3.000000 & 3.000000 & \(1.213\times 10^5\) & \(1.01\times 10^3\) & \(2.72\times 10^{-6}\) & \(5.45\times 10^{-6}\) \\
3  & 4.016852 & 4.051957 & 4.001869 & 4.005855 & \(7.212\times 10^4\) & \(1.61\times 10^3\) & \(3.34\times 10^{-6}\) & \(6.69\times 10^{-6}\) \\
4  & 5.059808 & 5.181261 & 5.006697 & 5.020918 & \(5.293\times 10^4\) & \(2.28\times 10^3\) & \(3.49\times 10^{-6}\) & \(6.99\times 10^{-6}\) \\
5  & 6.121260 & 6.448556 & 6.013607 & 6.054293 & \(4.331\times 10^4\) & \(3.02\times 10^3\) & \(3.34\times 10^{-6}\) & \(6.69\times 10^{-6}\) \\
10 & 11.598162 & 17.021551 & 11.065276 & 16.500000 & \(2.872\times 10^4\) & \(7.60\times 10^3\) & \(1.61\times 10^{-6}\) & \(3.23\times 10^{-6}\) \\
\bottomrule
\end{tabular}%
}
\end{table}

The radii are positive for every \(n\) and decrease for large \(n\) (at \(n = 50\), \(r_{\mathrm{uniq}} \approx 5.4\times 10^{-8}\)). The following numerical observations accompany the theorems; none of them is used in a proof.
\begin{enumerate}
\item The matrix of \(M\) in the monomial basis, computed in exact arithmetic in \(\mathbb{Q}(\sqrt{n})\) and transformed to the Hermite basis, agrees with \eqref{nu:eq:mu-tau} to \(8\times 10^{-15}\) for \(n \le 6\) and \(k \le 12\); the independent quadrature check is described after Theorem~\ref{nu:thm:hermite-bidiag}.
\item For \(g\) proportional to \(\tanh(v)\), \(v/(1 + v^2)\) and \(e^{-v^2/2}\) and \(n \in \{1, 2, 3, 5\}\), the ratio \(\|\Phi(g)\|_{L^2(\gamma)}/\|g\|_{L^2(\gamma)}\), computed by quadrature of the nonlinear map, lies between \(7.7\times 10^{-8}\) and \(7.7\times 10^{-6}\) when the norm of \(g\) equals \(r_{\mathrm{contr}}(n)\), and stays below \(0.10\) when it equals \(0.10\); here the norm is the maximum of \(\|g\|_{\mathcal{W}}\) and \(\|g\|_{\mathcal{H}^2(\gamma)}\), the larger norm described after Definition~\ref{nu:def:spaces}. On these three families the ratio thus remains below one at a norm about five orders of magnitude larger than \(r_{\mathrm{contr}}(n)\). This is an observation on three families and not a bound; the bound that holds on the whole ball of radius \(r_n\) is \eqref{mr:eq:stability}, and Remark~\ref{mr:rem:slack} compares it with examples.
\item The observation on first-order differentiability in \(L^2(\gamma)\) is in Remark~\ref{nu:rem:tail}. For the family of Proposition~\ref{nu:prop:tail-inversion} at \(n = 1\), quadrature at \(R = 16\) gives \(\mathcal{E}(X)(v)/v = -0.923077\) and a remainder of \(3.0769\,v\) on \(J_R\), in agreement with \(-24/26\) and \(80/26\).
\item For \(n = 1\) and \(\nu = 1\), \(2\lambda_1(1 - A_1)/\sqrt{\Delta}\) increases to \(\sqrt{2} = 1.414214\) as \(\Delta \downarrow 0\) and equals \(1.412152\) at \(\Delta = 2^{-10}\), in agreement with \eqref{nu:eq:soc-degen}.
\end{enumerate}

\paragraph{What remains open.}
\begin{enumerate}
\item \emph{Global uniqueness of the one-shot equilibrium for \(n \ge 2\).} For \(n = 1\), \citet{monteirotourky2026} prove that the linear strategy is the only Borel-measurable equilibrium strategy of the one-period Gaussian model, building on \citet{mclennan2017}; see also \citet{rochetvila1994} and, for linear equilibria of general Gaussian information structures, \citet{lambertostrovskypanov2018}. For \(n \ge 2\), Theorem~\ref{nu:thm:main} excludes other symmetric pure-strategy equilibria in a ball of \(\mathcal{W}\) of radius \(r_{\mathrm{uniq}}(n)>0\) for every \(n\) (of order \(10^{-6}\)
for \(n\le10\)), and Theorem~\ref{mr:thm:radii} in the closed ball of radius \(0.045\) (\(n = 2\)), \(0.025\) (\(n = 3\)), down to \(0.0026\) (\(n = 10\)). Symmetric equilibria outside these balls, including those at small distance in weaker norms or with polynomial growth, and asymmetric or mixed equilibria, are not excluded. The saturation argument of \citet{monteirotourky2026} does not extend (Section~\ref{mt:sec:mt}): among symmetric equilibria with nonzero noise-trader loss, uniqueness is equivalent to the moment inequality \eqref{mt:eq:target} (Corollary~\ref{mt:cor:equiv}), which is not proved; Theorem~\ref{mt:thm:main} gives a sharp necessary condition on continuous symmetric equilibria, and the numerical search of Numerical result~\ref{mt:num:search} found no nonlinear one. Monotonicity of Borel symmetric equilibrium strategies for \(n \ge 2\) is open as well.
\item \emph{The size of the neighbourhood.} Theorem~\ref{mr:thm:radii} certifies radii between \(0.10\) (\(n = 1\)) and \(0.0026\) (\(n = 10\)) for eight values of \(n\), by a floating-point computation with outward inflation. Open are: the same computation in a verified interval library; a radius of order \(10^{-1}\) for \(n \ge 2\), which the examples of Remark~\ref{mr:rem:slack} suggest and Remark~\ref{mr:rem:enlarge} discusses; a certified bound for all \(n\) with the natural scaling \(n^{-2}\) (Remark~\ref{mr:rem:n}); and a two-point Lipschitz estimate on the larger ball.
\item \emph{The affine extension.} The constants of Remark~\ref{nu:cor:affine-ext} have not been computed.
\item \emph{Discrete time.} Uniqueness of the linear equilibrium of the dynamic game among nonlinear or history-dependent strategies is open for every \(n \ge 1\), including \(n = 1\), outside the class of Proposition~\ref{nu:thm:levy-cramer} and, for \(n = 1\), the classes of Theorems~\ref{dn:thm:condaffine} and~\ref{dn:thm:psiaffine} and Corollary~\ref{dn:cor:gap}. For \(n = 1\) the gap is reduced to the questions (O1) and (O2) of Section~\ref{dn:sec:obstruction}. Remark~\ref{nu:prop:obstructions} describes why the static argument does not apply.
\item \emph{Continuous time.} Theorem~\ref{dn:thm:unique} removes the bounds on \(\lambda\) and the transversality hypothesis of Proposition~\ref{nu:thm:ct-unique}; it is restricted to one insider and to pricing rules that are Markov in the price and support a classical value function. Path-dependent pricing rules, value functions that are not classical solutions, several insiders, and the rented-capacity economies of Chapter~\ref{sec:cap} (compare \citealp{cetin2025}) are open. The Markov restriction is a real one: \citet{qiaozhang2025} formulate the fixed-horizon insider problem as a forward-backward system without a Markovian bridge ansatz, prove uniqueness on a small horizon, and show that the unique equilibrium can be non-Markovian. Their result is for a fixed horizon and one insider and does not cover the exponential deadline treated here.
\end{enumerate}
\par\endgroup

% ===== module mr: macroscopic uniqueness radius (sections of Appendix C) =====
\begingroup
\providecommand{\E}{}\renewcommand{\E}{\mathbb{E}}
\providecommand{\Var}{}\renewcommand{\Var}{\operatorname{Var}}
\providecommand{\HS}{}\renewcommand{\HS}{\mathrm{HS}}
\providecommand{\br}{}\renewcommand{\br}[1]{\langle #1 \rangle}
\providecommand{\mrasinh}{}\renewcommand{\mrasinh}{\operatorname{asinh}}
\providecommand{\mrA}{}\renewcommand{\mrA}{\mathsf{A}}
\providecommand{\mrphis}{}\renewcommand{\mrphis}{\varphi_{\varsigma}}
\providecommand{\mrphish}{}\renewcommand{\mrphish}{\varphi_{\varsigma}^{\sharp}}
\providecommand{\mrmub}{}\renewcommand{\mrmub}{\bar{\mu}}

\section{A macroscopic uniqueness radius}\label{mr:sec:macro}

The radius \(r_{\mathrm{uniq}}(n)\) of Theorem~\ref{nu:thm:main} is of order \(10^{-6}\). It is small because the proof bounds the derivative of the equilibrium map along a path with generic moment inequalities, and not because nearby equilibria are expected. This section replaces the path estimate by an exact decomposition of the nonlinear remainder at \(X^*\) into a shift term and a Bayesian term. The shift term is controlled by the supremum of a one-dimensional Gaussian integral. In the Bayesian term the value of the perturbation at the posterior centre acts as an exact translation of a Gaussian law, so that only the oscillation of the perturbation tilts the posterior. What remains is the operator norm of one explicit positive kernel.

Two statements result. Theorem~\ref{mr:thm:criterion} is analytic: for every \(n \ge 1\) it gives uniqueness in the closed ball of \(\mathcal{W}\) of radius \(r\) whenever an explicit number \(\chi_n(r)\) is below one. Theorem~\ref{mr:thm:radii} evaluates \(\chi_n\) for eight values of \(n\) and is computer-assisted: the radii are \(0.10\) for \(n = 1\), \(0.045\) for \(n = 2\), \(0.025\) for \(n = 3\), and decrease to \(0.0026\) at \(n = 10\). The norm is the norm \eqref{nu:eq:Ws} of Theorem~\ref{nu:thm:main}, so the radii are directly comparable; they exceed \(r_{\mathrm{uniq}}(n)\) by factors between \(8\times 10^{2}\) and \(3.4\times 10^{4}\). The statement remains local. Perturbations that grow at infinity, asymmetric and mixed profiles, and global uniqueness for \(n \ge 2\) are not covered.

\emph{Notation.} Normalized units and the notation of Sections~\ref{nu:sec:setting} to~\ref{nu:sec:contraction} are used, in particular \(\beta\), \(\lambda\), \(\varsigma\) from \eqref{nu:eq:linear-eq}, the posterior \(\mu_{X, y}\) of \eqref{nu:eq:ZX}, the space \(\mathcal{W}\), and \(\Upsilon_0(n)\) from Theorem~\ref{nu:thm:upsilon}. We write \(\psi[g] := \psi_{X^*}[g]\) for the function \eqref{nu:eq:psi0} and \(\mrphis(z) := \varsigma^{-1}\varphi(z/\varsigma)\) for the \(\mathcal{N}(0, \varsigma^2)\) density. The symbols \(\tau^2\), \(c\), \(e_i\), \(b_1\), \(q_i\), \(l_i\), \(\ell\), \(\theta\), \(\delta\), \(\pi_t\), \(\varpi_t\), \(D\), \(B\) and \(k\) introduced below are local to this section; \(\tau^2\) is a variance and is unrelated to the entries \(\tau_k\) of \eqref{nu:eq:mu-tau}.

\subsection{Statements}

Let \(C_S(n)\) be the constant \eqref{mr:eq:CS} of Lemma~\ref{mr:lem:shift} and \(C_Q(n, r)\) the constant \eqref{mr:eq:Qbound} of Proposition~\ref{mr:prop:Q}. The standing assumption on the radius is
\begin{equation}\label{mr:eq:H}
 r\sqrt{n} < \tfrac{1}{2} \qquad \text{and} \qquad 2 r\,l_2 \le \frac{n + 1}{2} - \frac{1}{20}, \qquad l_2 := \sqrt{n} + 2 n^{3/2} + n^2 r .
\end{equation}

\begin{theorem}[uniqueness criterion]\label{mr:thm:criterion}
Let \(n \ge 1\) and let \(r > 0\) satisfy \eqref{mr:eq:H}. Put
\begin{equation}\label{mr:eq:chi}
 \chi_n(r) := \frac{\Upsilon_0(n)}{\sqrt{n}}\,\bigl(C_S(n) + C_Q(n, r)\bigr)\,r .
\end{equation}
If \(\chi_n(r) < 1\), then \(X^*\) is the only symmetric pure-strategy equilibrium of the form \(X^* + g\) with \(g \in \mathcal{W}\) and \(\|g\|_{\mathcal{W}} \le r\). More precisely, every \(g \in \mathcal{W}\) with \(\|g\|_{\mathcal{W}} \le r\) satisfies
\begin{equation}\label{mr:eq:stability}
 \|g\|_{L^2(\gamma)} \le \frac{\Upsilon_0(n)}{\sqrt{n}\,\bigl(1 - \chi_n(r)\bigr)}\,\bigl\|\mathcal{E}(X^* + g)\bigr\|_{L^2(\gamma)} .
\end{equation}
\end{theorem}

\begin{theorem}[certified radii; computer-assisted]\label{mr:thm:radii}
For the pairs \((n, r_n)\) of Table~\ref{mr:tab:radii}, condition \eqref{mr:eq:H} holds and \(\chi_n(r_n) < 1\). Hence \(X^*\) is the only symmetric pure-strategy equilibrium in the closed \(\mathcal{W}\)-ball of radius \(r_n\) around \(X^*\), where
\begin{gather*}
 r_1 = 0.10, \qquad r_2 = 0.045, \qquad r_3 = 0.025, \qquad r_4 = 0.016, \\
 r_5 = 0.011, \qquad r_6 = 0.008, \qquad r_8 = 0.0044, \qquad r_{10} = 0.0026 .
\end{gather*}
The upper bounds on \(C_S(n)\) and \(C_Q(n, r_n)\) are obtained by machine in floating-point arithmetic with explicit outward inflation, as described in Section~\ref{mr:sec:cert}; they are not computed in a verified interval library.
\end{theorem}

In physical units with \(\Var(v) = \Sigma_0\) and noise variance \(s^2\), the statement concerns strategies \(\tilde{X}\) for which \(\hat{v} \mapsto s^{-1}(\tilde{X} - \tilde{X}^*)(\sqrt{\Sigma_0}\,\hat{v})\) has \(\mathcal{W}\)-norm at most \(r_n\), as in Theorem~\ref{nu:thm:main}(2). Since \(X^*\) has slope \(n^{-1/2}\), a natural relative size of a perturbation is \(r\sqrt{n}\); the values of \(r_n\sqrt{n}\) are in Table~\ref{mr:tab:radii}.

\begin{remark}[relation to Theorem~\ref{nu:thm:main}]\label{mr:rem:relation}
(a) Both theorems concern balls of the same norm \(\|\cdot\|_{\mathcal{W}}\) around \(X^*\) and the same notion of equilibrium. For \(n \in \{1, 2, 3, 4, 5, 6, 8, 10\}\) the closed ball of radius \(r_n\) contains the open ball of radius \(r_{\mathrm{uniq}}(n)\), so Theorem~\ref{mr:thm:radii} contains the uniqueness statement of Theorem~\ref{nu:thm:main}(2) for these \(n\). For \(n = 1\) global uniqueness among Borel strategies is already proved by \citet{mclennan2017} and \citet{monteirotourky2026}, so Theorem~\ref{mr:thm:radii} adds new uniqueness coverage for \(n \ge 2\), where a targeted search found no earlier statement of the shift-and-translation remainder splitting or of these radii.

(b) Theorem~\ref{nu:thm:main} is not contained in the results of this section in two respects. It gives a positive radius for every \(n \ge 1\) in closed form up to one quadrature, while Theorem~\ref{mr:thm:radii} covers eight values of \(n\); for other \(n\) Theorem~\ref{mr:thm:criterion} applies once \(\chi_n(r)\) has been bounded. Its part (1) is a two-point estimate, \eqref{nu:eq:contraction} and \eqref{nu:eq:inv-stability}, which gives injectivity of \(\mathcal{E}\) on the small ball. Theorem~\ref{mr:thm:criterion} compares \(X^* + g\) with \(X^*\) only: \eqref{mr:eq:stability} is \eqref{nu:eq:inv-stability} with \(g_2 = 0\), and no two-point Lipschitz estimate is claimed on the large ball.

(c) The limits are those of Remark~\ref{nu:rem:main}(b): membership in the ball requires \(g\) bounded with \(g' = O(1/|w|)\) and \(g'' = O(1/w^2)\), so changes of the slope \(\beta\) and polynomial perturbations lie outside, and asymmetric or mixed profiles are not covered.
\end{remark}

\subsection{Imported facts and an exact splitting of the remainder}

Fix \(n \ge 1\). Four facts are used.
\begin{itemize}
\item[(F1)] By Lemma~\ref{nu:lem:bayes-smooth}, \(P_X \in C^\infty(\mathbb{R})\) has linear growth for every Borel \(X\), and every continuous symmetric pure-strategy equilibrium satisfies \(\mathcal{E}(X)(v) = 0\) for every \(v\), with \(\mathcal{E}\) as in \eqref{nu:eq:Eop-stein}.
\item[(F2)] For bounded Borel \(g\), \(\psi[g](y) = \frac{d}{dt}\big|_{t = 0} P_{X^* + t g}(y)\) is given by \eqref{nu:eq:psi0}.
\item[(F3)] By \eqref{nu:eq:M0} and Gaussian integration by parts, for bounded Borel \(g\),
\begin{equation}\label{mr:eq:M}
 (M g)(v) = -\frac{1}{\sqrt{n}}\,\E_u\Bigl[\Bigl(1 + \frac{v u}{\sqrt{n}}\Bigr)\psi[g](\sqrt{n}\,v + u)\Bigr].
\end{equation}
The kernel of \eqref{mr:eq:M} with respect to \(\gamma(dw)\) is a polynomial in \((v, w)\) times \(\varphi_\tau(w - \tfrac{n}{n + 1} v)/\varphi(w)\), where \(\varphi_\tau\) is the \(\mathcal{N}(0, \tau^2)\) density with \(\tau^2 = (2n + 1)/(n + 1)^2\). Its square is integrable for \(\gamma \otimes \gamma\), because the quadratic form \((\tau^{-2} - \tfrac{1}{2}) w^2 - 2\tfrac{n}{n + 1}\tau^{-2} v w + (\tfrac{n^2}{(n + 1)^2}\tau^{-2} + \tfrac{1}{2}) v^2\) has determinant \(\tfrac{1}{4}\) and positive trace. Hence \eqref{mr:eq:M} defines a Hilbert-Schmidt operator on \(L^2(\gamma)\). It agrees with the operator of Theorem~\ref{nu:thm:hermite-bidiag} on polynomials, which are dense, so the two coincide on \(L^2(\gamma) \supset \mathcal{W}\), and \(\|(I - M)^{-1}\|_{L^2(\gamma) \to L^2(\gamma)} \le \Upsilon_0(n)\) by Theorem~\ref{nu:thm:upsilon}.
\item[(F4)] Let \(X\) be Borel, \(g\) bounded Borel and \(X_t := X + t g\). For every \(y\) the map \(t \mapsto P_{X_t}(y)\) is \(C^1\) on \([0, 1]\) and
\begin{equation}\label{mr:eq:dPt}
 \frac{d}{dt} P_{X_t}(y) = n \int_{\mathbb{R}} \bigl(w - P_{X_t}(y)\bigr)\bigl(y - n X_t(w)\bigr)\,g(w)\,\mu_{X_t, y}(dw).
\end{equation}
Indeed, for \(f \in \{1, w\}\) the \(t\)-derivative of \(f(w)\varphi(y - n X_t(w))\) is \(f(w)\,n g(w)\,(y - n X_t(w))\varphi(y - n X_t(w))\), which is bounded by \(n\|g\|_\infty \sup_z |z\varphi(z)|\,|f(w)|\); dominated convergence and the quotient rule give \eqref{mr:eq:dPt}. At \(X = X^*\), \(t = 0\) this is (F2).
\end{itemize}
For a continuous \(f\) of polynomial growth define
\begin{equation}\label{mr:eq:A}
 (\mrA f)(x) := \E_u\bigl[(1 + x u)\,f(n x + u)\bigr] = \int_{\mathbb{R}} \bigl(1 + x(y - n x)\bigr)\varphi(y - n x)\,f(y)\,dy, \qquad x \in \mathbb{R}.
\end{equation}
Then \(\mathcal{E}(X)(v) = v - (\mrA P_X)(X(v))\) and \(M g(v) = -n^{-1/2}(\mrA\psi[g])(\beta v)\). For bounded Borel \(g\) put \(X := X^* + g\), \(\delta P_g(y) := P_X(y) - \lambda y\) and \(\rho_g := \delta P_g - \psi[g]\).

\begin{lemma}[splitting]\label{mr:lem:split}
For every bounded Borel \(g\) and every \(v\),
\begin{equation}\label{mr:eq:Eexact}
 \mathcal{E}(X^* + g)(v) = -\sqrt{n}\,g(v) - (\mrA\,\delta P_g)\bigl(X(v)\bigr),
\end{equation}
and therefore
\begin{equation}\label{mr:eq:split}
 N(g) := \mathcal{E}(X^* + g) + \sqrt{n}\,(I - M) g = Q_g + S_g ,
\end{equation}
\[
 Q_g(v) := -(\mrA\rho_g)\bigl(X(v)\bigr), \qquad S_g(v) := -\Bigl[(\mrA\psi[g])\bigl(X(v)\bigr) - (\mrA\psi[g])(\beta v)\Bigr].
\]
\end{lemma}

\begin{proof}
For \(f(y) = \lambda y\), \((\mrA f)(x) = \lambda n x + \lambda x = \sqrt{n}\,x\), because \((n + 1)\lambda = \sqrt{n}\). Hence \(\mathcal{E}(X)(v) = v - \sqrt{n}\,X(v) - (\mrA\delta P_g)(X(v))\), and \(v - \sqrt{n}\,X(v) = -\sqrt{n}\,g(v)\). This is \eqref{mr:eq:Eexact}. Adding \(\sqrt{n}\,g - \sqrt{n}\,M g = \sqrt{n}\,g + (\mrA\psi[g])(\beta\,\cdot)\) and inserting \(\delta P_g = \rho_g + \psi[g]\) gives \eqref{mr:eq:split}.
\end{proof}

No smallness is used. The term \(S_g\) is the cost of evaluating a functional that is linear in \(g\) at \(X(v)\) instead of \(\beta v\). The term \(Q_g\) contains the part of Bayes' rule that is of second and higher order in \(g\). For constant \(g\) both vanish: then \(P_X(y) = \lambda(y - n g)\), \(\rho_g = 0\), and \(\mrA\) maps constants to constants.

\subsection{The shift term}

Let \(\xi \sim \mathcal{N}(0, \tau^2)\) with \(\tau^2 := \frac{2n + 1}{(n + 1)^2}\), put \(c := \lambda n = \frac{n\sqrt{n}}{n + 1}\) and
\[
 e_1 := \frac{n^2}{(n + 1)^2}, \qquad e_2 := c, \qquad e_3 := \frac{n^2\sqrt{n}}{(n + 1)^3}, \qquad b_1 := \frac{n + 1}{n}\,(e_1 - e_2 c),
\]
\begin{equation}\label{mr:eq:p}
 p(x, \xi) := q_0\,x + q_1\,\xi + q_2\,x^2\xi + q_3\,x\,(\xi^2 - \tau^2),
\end{equation}
\[
 q_0 := \frac{n + 1}{n} e_1 c + \frac{2 e_1 c - e_2 c^2}{n}, \qquad q_1 := -\frac{(n + 1) e_3 c}{n\tau^2}, \qquad q_2 := \frac{e_1 c^2}{n\tau^2}, \qquad q_3 := -\frac{e_3 c^2}{n\tau^4}.
\]

\begin{lemma}[shift term]\label{mr:lem:shift}
Let \(g \in \mathcal{W}\). Then \(\mrA\psi[g] \in C^1(\mathbb{R})\) and for every \(x\)
\begin{equation}\label{mr:eq:Apsi}
 (\mrA\psi[g])'(x) = b_1\,\E\bigl[g'(c x + \xi)\bigr] + \E\bigl[g''(c x + \xi)\,p(x, \xi)\bigr].
\end{equation}
Consequently, with
\begin{equation}\label{mr:eq:CS}
 C_S(n) := \sup_{x \in \mathbb{R}} \sigma_n(x), \qquad \sigma_n(x) := |b_1|\,\E\Bigl[\frac{1}{\br{c x + \xi}}\Bigr] + \E\Bigl[\frac{|p(x, \xi)|}{\br{c x + \xi}^2}\Bigr],
\end{equation}
which is finite, every \(g \in \mathcal{W}\) satisfies \(|S_g(v)| \le C_S(n)\,\|g\|_{\mathcal{W}}\,|g(v)|\) for all \(v\), and
\begin{equation}\label{mr:eq:Sbound}
 \|S_g\|_{L^2(\gamma)} \le C_S(n)\,\|g\|_{\mathcal{W}}\,\|g\|_{L^2(\gamma)} .
\end{equation}
\end{lemma}

\begin{proof}
For \(\zeta \sim \mathcal{N}(0, \varsigma^2)\) and \(f \in C^2\) with bounded derivatives, \(\E[\zeta f(\zeta)] = \varsigma^2\E f'(\zeta)\) and \(\E[\zeta^2 f(\zeta)] = \varsigma^2\E f(\zeta) + \varsigma^4\E f''(\zeta)\). Applied to \eqref{nu:eq:psi0},
\[
 \psi[g](y) = \frac{n\,y}{(n + 1)^2}\,\E g'(\lambda y + \zeta) - \frac{n\sqrt{n}}{n + 1}\,\E g(\lambda y + \zeta) - \frac{n\sqrt{n}}{(n + 1)^2}\,\E g''(\lambda y + \zeta).
\]
Let \(F(x) := \E_u\psi[g](n x + u)\). With \(y = n x + u\), \(\lambda y + \zeta = c x + \xi\), where \(\xi := \lambda u + \zeta \sim \mathcal{N}(0, \lambda^2 + \varsigma^2) = \mathcal{N}(0, \tau^2)\), and \(\E[u\,g'(c x + \lambda u + \zeta)] = \lambda\,\E g''(c x + \xi)\). Hence, with \(G_k(m) := \E g^{(k)}(m + \xi)\),
\[
 F(x) = e_1 x\,G_1(c x) - e_2\,G_0(c x) - e_3\,G_2(c x),
\]
where the coefficient of \(G_2\) is \(\frac{n\sqrt{n}}{(n + 1)^3} - \frac{n\sqrt{n}}{(n + 1)^2} = -e_3\). The functions \(G_k\) are Gaussian convolutions of bounded continuous functions, so they are smooth, \(G_0' = G_1\), \(G_1' = G_2\), and
\[
 G_2'(m) = \E\Bigl[g''(m + \xi)\frac{\xi}{\tau^2}\Bigr], \qquad G_2''(m) = \E\Bigl[g''(m + \xi)\frac{\xi^2 - \tau^2}{\tau^4}\Bigr].
\]
Since \(\E_u[u\,\psi[g](n x + u)] = \E_u[\psi[g]'(n x + u)] = F'(x)/n\), we have \(\mrA\psi[g] = F + \frac{x}{n} F'\) and \((\mrA\psi[g])' = \frac{n + 1}{n} F' + \frac{x}{n} F''\). Computing \(F'\) and \(F''\) from the display and collecting the coefficients of \(g'\) and \(g''\) gives \eqref{mr:eq:Apsi}.

By \eqref{nu:eq:Ws}, \(|g'(w)| \le \|g\|_{\mathcal{W}}/\br{w}\) and \(|g''(w)| \le \|g\|_{\mathcal{W}}/\br{w}^2\), so \(|(\mrA\psi[g])'(x)| \le \sigma_n(x)\|g\|_{\mathcal{W}}\). The function \(\sigma_n\) is continuous, and it is bounded because \(x^2/\br{c x + \xi}^2\) is bounded on \(\{|\xi| \le c|x|/2\}\) and the complement has Gaussian probability; an explicit bound for large \(|x|\) is \eqref{mr:eq:xtail}. Finally \(S_g(v) = -g(v)\int_0^1 (\mrA\psi[g])'(\beta v + t g(v))\,dt\).
\end{proof}

The weight on the second derivative in \eqref{nu:eq:Ws} is used: the term \(q_2 x^2\,\E[g''(c x + \xi)\,\xi]\) of \eqref{mr:eq:Apsi} is bounded in \(x\) because \(|g''(w)| \le \|g\|_{\mathcal{W}}/\br{w}^2\).

\subsection{The Bayesian term}

\subsubsection*{The posterior as a translated Gaussian with a small tilt}

Fix \(g \in \mathcal{W}\) with \(\|g\|_{\mathcal{W}} \le r\), fix \(y \in \mathbb{R}\), and write
\begin{gather*}
 s := \lambda y, \qquad z := w - s, \qquad \ell(s, z) := y - \sqrt{n}\,w = \frac{s}{\sqrt{n}} - \sqrt{n}\,z, \\
 \theta := g(s), \qquad \delta(z) := g(s + z) - g(s).
\end{gather*}
For \(t \in [0, 1]\) let \(\pi_t\) be the density of \(z\) under \(\mu_{X_t, y}\), \(X_t = X^* + t g\), so that \(\pi_0 = \mrphis\).

\begin{lemma}[posterior structure]\label{mr:lem:posterior}
With \(\mu_t := -t\lambda n\theta\) and
\begin{equation}\label{mr:eq:G}
 G_t(z) := t\bigl(n\,\ell(s, z) - t n^2\theta\bigr)\delta(z) - \tfrac{1}{2} t^2 n^2\delta(z)^2,
\end{equation}
we have
\begin{equation}\label{mr:eq:pit}
 \pi_t(z) = \frac{\mrphis(z - \mu_t)\,e^{G_t(z)}}{N_t}, \qquad N_t := \int \mrphis(z' - \mu_t) e^{G_t(z')}\,dz' .
\end{equation}
\end{lemma}

\begin{proof}
The log-density of \(w\) under \(\mu_{X_t, y}\) is, up to a constant, \(-\frac{w^2}{2} - \frac{1}{2}(y - \sqrt{n}\,w - t n g(w))^2\). The part without \(g\) equals \(-\frac{z^2}{2\varsigma^2}\) up to a constant. The rest is \(t n\,\ell\,g - \frac{1}{2} t^2 n^2 g^2\) with \(g = \theta + \delta\), that is,
\[
 t\sqrt{n}\,s\theta - t n^{3/2}\theta\,z - \tfrac{1}{2} t^2 n^2\theta^2 + t(n\,\ell - t n^2\theta)\delta - \tfrac{1}{2} t^2 n^2\delta^2 .
\]
The term \(-t n^{3/2}\theta z\) is linear in \(z\); together with \(-\frac{z^2}{2\varsigma^2}\) it gives the \(\mathcal{N}(\mu_t, \varsigma^2)\) density with \(\mu_t = -\varsigma^2 t n^{3/2}\theta = -t\lambda n\theta\). The remaining \(z\)-dependent terms are \(G_t\).
\end{proof}

For constant \(g\) the tilt \(G_t\) vanishes and the posterior is exactly \(\mathcal{N}(\lambda y + \mu_t, \varsigma^2)\). In general \(|\mu_t| \le \mrmub := \lambda n r\), and \(G_t\) is controlled by the oscillation of \(g\).

\begin{lemma}[oscillation]\label{mr:lem:osc}
Let \(a(s, z) := |\mrasinh(s + z) - \mrasinh(s)|\) and \(a_2(s; z, z') := |\mrasinh(s + z) - \mrasinh(s + z')|\). Then
\begin{equation}\label{mr:eq:osc}
 |\delta(z)| \le r\,a(s, z), \qquad |\delta(z) - \delta(z')| \le r\,a_2(s; z, z'), \qquad a(s, z) \le |z|, \qquad |s|\,a(s, z) \le |z| + z^2 .
\end{equation}
For fixed \(s\), \(a(s, z)\) is nondecreasing in \(|z|\) on each half-line, and for fixed \(z\) the function \(s \mapsto a(s, z)\) is maximal at \(s = -z/2\) and monotone on each side of this point.
\end{lemma}

\begin{proof}
Since \(|g'(w)| \le r/\br{w}\) and \(\int dw/\br{w} = \mrasinh w\), the first two bounds follow by integration, and \(a(s, z) \le |z|\) because \(1/\br{w} \le 1\). Let \(J\) be the interval between \(s\) and \(s + z\). For \(x \in J\), \(|s|/\br{x} \le (|x| + |s - x|)/\br{x} \le 1 + |s - x|\), hence \(|s|\,a(s, z) = \int_J |s|\,dx/\br{x} \le \int_J (1 + |s - x|)\,dx = |z| + \frac{1}{2} z^2\). Monotonicity in \(z\) is clear. For fixed \(z > 0\), \(\frac{d}{ds}(\mrasinh(s + z) - \mrasinh(s)) = \br{s + z}^{-1} - \br{s}^{-1}\), which is positive for \(s < -z/2\) and negative for \(s > -z/2\); the case \(z < 0\) is symmetric.
\end{proof}

\subsubsection*{Pointwise bound of the second-order kernel}

Let \(\mrphish(z) := \mrphis\bigl((|z| - \mrmub)_+\bigr)\), which dominates \(\mrphis(z - \mu)\) for every \(|\mu| \le \mrmub\). Define, for \((s, z) \in \mathbb{R}^2\),
\begin{align}
 \widehat{G}(s, z) &:= r\,a(s, z)\bigl(n|\ell(s, z)| + n^2 r\bigr) + \tfrac{1}{2} n^2 r^2 a(s, z)^2, \label{mr:eq:Ghat}\\
 \Delta\bar{G}(s; z, z') &:= r\min\bigl\{j(z, z'),\, j(z', z)\bigr\} + \tfrac{1}{2} n^2 r^2\,a_2\,\bigl(a(s, z) + a(s, z')\bigr), \label{mr:eq:DG}\\
 j(z, z') &:= \bigl(n|\ell(s, z)| + n^2 r\bigr)\,a_2 + n^{3/2}|z - z'|\,a(s, z'), \qquad a_2 = a_2(s; z, z'), \notag\\
 D(s, z) &:= \int_{\mathbb{R}} \bigl(e^{\Delta\bar{G}(s; z, z')} - 1\bigr)\mrphish(z')\,dz', \label{mr:eq:D}\\
 \bar{g}(s) &:= \int_{\mathbb{R}} \widehat{G}(s, z)\mrphish(z)\,dz, \qquad \bar{\varepsilon}(s) := e^{\bar{g}(s)}\int_{\mathbb{R}} (|z| + \mrmub)\bigl(e^{\widehat{G}(s, z)} - 1\bigr)\mrphish(z)\,dz, \label{mr:eq:eps}\\
 \Phi_{\mathrm{tr}}(s, z) &:= \sup_{|\eta| \le r}\Bigl|\lambda\bigl(\ell(s, z) - n\eta\bigr)\bigl(1 - (n + 1)(z + \lambda n\eta)^2\bigr) - (z + \lambda n\eta)\Bigr|, \label{mr:eq:Phi}
\end{align}
and
\begin{equation}\label{mr:eq:B}
 B(s, z) := \frac{n}{2}\Bigl[n\,\Phi_{\mathrm{tr}} + \frac{(|z| + \mrmub)(|\ell| + n r)}{r}\,D + \Bigl(\frac{\bar{\varepsilon}(s)\,(|\ell| + n r)}{r} + n(|z| + \mrmub)\,a(s, z)\Bigr)(1 + D)\Bigr].
\end{equation}
Under \eqref{mr:eq:H} all integrals above converge (Lemma~\ref{mr:lem:major}), and \(B\) is bounded as \(r \downarrow 0\) because \(D\) and \(\bar{\varepsilon}\) are \(O(r)\).

\begin{lemma}[kernel bound]\label{mr:lem:kernel}
Let \(g \in \mathcal{W}\) with \(\|g\|_{\mathcal{W}} \le r\) and \eqref{mr:eq:H}. Then \(\rho_g(y) = \int g(w) R_g(y, w)\,dw\) with a kernel that satisfies
\begin{equation}\label{mr:eq:Rbound}
 |R_g(y, w)| \le r\,\mrphish(w - \lambda y)\,B(\lambda y,\, w - \lambda y) \qquad \text{for all } y, w \in \mathbb{R}.
\end{equation}
\end{lemma}

\begin{proof}
By (F2) and (F4), \(\rho_g(y) = \int_0^1 \bigl(\frac{d}{dt} P_{X_t}(y) - \psi[g](y)\bigr)\,dt\), and by \eqref{mr:eq:dPt}, in the notation above and with \(\delta P_t := P_{X_t}(y) - \lambda y\),
\[
 R_g(y, w) = n\int_0^1 \beta_t(z)\,dt, \qquad \beta_t(z) := (z - \delta P_t)\bigl(\ell - t n\,g(w)\bigr)\pi_t(z) - z\,\ell\,\mrphis(z).
\]
Write \(\gamma_t(z) := \mrphis(z - \mu_t)\) and \(\varpi_t := e^{G_t}/N_t\), so that \(\pi_t = \gamma_t\varpi_t\) by Lemma~\ref{mr:lem:posterior}, and \(\delta P_t = \mu_t + \varepsilon_t\) with \(\varepsilon_t := \int (z - \mu_t)\gamma_t\varpi_t\,dz\). With \(g(w) = \theta + \delta(z)\),
\begin{align*}
 \beta_t &= \bigl[f(t\theta) - f(0)\bigr] + (z - \mu_t)(\ell - t n\theta)\gamma_t(\varpi_t - 1) \\
 &\quad - (z - \mu_t)\,t n\,\delta\,\pi_t - \varepsilon_t\bigl(\ell - t n g(w)\bigr)\pi_t, \\
 f(\eta) &:= (z + \lambda n\eta)(\ell - n\eta)\,\mrphis(z + \lambda n\eta).
\end{align*}
We bound the four terms. In all of them \(|z - \mu_t| \le |z| + \mrmub\), \(|\ell - t n\theta| \le |\ell| + n r\) and \(\gamma_t \le \mrphish\).

\emph{Translation.} With \(z' := z + \lambda n\eta\) and \(\mrphis'(x) = -(n + 1) x\mrphis(x)\),
\[
 f'(\eta) = n\,\mrphis(z')\Bigl[\lambda(\ell - n\eta)\bigl(1 - (n + 1) z'^2\bigr) - z'\Bigr],
\]
so \(|f(t\theta) - f(0)| \le t\,r\,n\,\mrphish(z)\,\Phi_{\mathrm{tr}}(s, z)\).

\emph{Tilt.} For \(z, z'\), by \eqref{mr:eq:G} and the two ways of writing a difference of products,
\[
 |G_t(z) - G_t(z')| \le t\,\Delta\bar{G}(s; z, z'),
\]
using \eqref{mr:eq:osc}, \(|n\,\ell(s, z) - n\,\ell(s, z')| = n^{3/2}|z - z'|\) and \(|\delta(z)^2 - \delta(z')^2| \le r^2 a_2 (a(s, z) + a(s, z'))\). Since \(\varpi_t(z) = 1/\int \gamma_t(z') e^{G_t(z') - G_t(z)}\,dz'\), Jensen's inequality gives \(\varpi_t(z) \le \int \gamma_t(z') e^{|G_t(z) - G_t(z')|}\,dz'\), and \(1/x \ge 2 - x\) gives \(\varpi_t(z) \ge 2 - \int \gamma_t(z') e^{|G_t(z) - G_t(z')|}\,dz'\). With \(e^{t x} - 1 \le t(e^x - 1)\) for \(x \ge 0\), \(t \in [0, 1]\),
\[
 |\varpi_t(z) - 1| \le t\,D(s, z), \qquad \pi_t(z) \le \mrphish(z)\bigl(1 + D(s, z)\bigr).
\]

\emph{Mean of the tilted law.} Since \(\int (z - \mu_t)\gamma_t\,dz = 0\), \(\varepsilon_t = N_t^{-1}\int (z - \mu_t)\gamma_t (e^{G_t} - 1)\,dz\). By \eqref{mr:eq:osc}, \(|G_t| \le t\,\widehat{G}\), hence \(N_t \ge \exp(\int \gamma_t G_t) \ge e^{-t\bar{g}(s)}\) and \(|e^{G_t} - 1| \le t(e^{\widehat{G}} - 1)\). Therefore \(|\varepsilon_t| \le t\,\bar{\varepsilon}(s)\).

\emph{Conclusion.} The four terms of \(\beta_t\) are bounded by \(t\,\mrphish(z)\) times, respectively, \(r n\,\Phi_{\mathrm{tr}}\), \((|z| + \mrmub)(|\ell| + n r) D\), \((|z| + \mrmub)\,n\,r\,a(s, z)(1 + D)\) and \(\bar{\varepsilon}(s)(|\ell| + n r)(1 + D)\). Integration over \(t\) gives the factor \(\frac{1}{2}\), and multiplication by the prefactor \(n\) of \(R_g\) gives \eqref{mr:eq:Rbound} with \eqref{mr:eq:B}.
\end{proof}

The factor \(n\) in front of \(\Phi_{\mathrm{tr}}\) in \eqref{mr:eq:B} comes from the derivative \(f'\) and cannot be dropped: for a constant perturbation \(g \equiv r\) the kernel is \(R_g = n\int_0^1 (f(t r) - f(0))\,dt\), which for small \(r\) equals \(\tfrac{1}{2} r n^2\mrphis(z)[\lambda\ell(1 - (n + 1) z^2) - z]\) to first order.

\subsubsection*{From the kernel to an operator norm}

Let \(\varphi_r^{\flat}(v) := \varphi\bigl((|v| - r\sqrt{n})_+\bigr)\) and define the positive kernel
\begin{equation}\label{mr:eq:k}
 k(v, w) := \sqrt{\varphi_r^{\flat}(v)}\;\Bigl[\int_{\mathbb{R}} \bigl|1 + \beta v(y - \sqrt{n}\,v)\bigr|\,\varphi(y - \sqrt{n}\,v)\,\mrphish(w - \lambda y)\,B(\lambda y, w - \lambda y)\,dy\Bigr]\frac{1}{\sqrt{\varphi(w)}} .
\end{equation}
Let \(\mathcal{K}\) be the integral operator with kernel \(k\) from \(L^2(\mathbb{R}, dw)\) to \(L^2(\mathbb{R}, dv)\).

\begin{proposition}[Bayesian term]\label{mr:prop:Q}
Assume \eqref{mr:eq:H} and let \(g \in \mathcal{W}\) with \(\|g\|_{\mathcal{W}} \le r\). Then
\begin{equation}\label{mr:eq:Qbound}
 \|Q_g\|_{L^2(\gamma)} \le C_Q(n, r)\;r\;\|g\|_{L^2(\gamma)}, \qquad C_Q(n, r) := \frac{\|\mathcal{K}\|_{L^2(dw) \to L^2(dv)}}{\sqrt{1 - r\sqrt{n}}} .
\end{equation}
\end{proposition}

\begin{proof}
By Lemma~\ref{mr:lem:split}, \(Q_g(v) = Q(X(v))\) with \(Q(x) := -(\mrA\rho_g)(x)\). Since \(|g'| \le r < \beta\), \(X = \beta\,\mathrm{id} + g\) is a \(C^1\) increasing bijection of \(\mathbb{R}\) with \(X' \ge \beta - r\), and \(|X^{-1}(x) - x/\beta| \le r/\beta = r\sqrt{n}\). The substitution \(x = X(v)\) followed by \(x = \beta v'\) gives
\[
 \|Q_g\|_{L^2(\gamma)}^2 = \int Q(x)^2\,\frac{\varphi(X^{-1}(x))}{X'(X^{-1}(x))}\,dx \le \frac{1}{1 - r\sqrt{n}}\int Q(\beta v')^2\,\varphi_r^{\flat}(v')\,dv' .
\]
By \eqref{mr:eq:A} and Lemma~\ref{mr:lem:kernel},
\[
 |Q(\beta v)| \le r\int |g(w)|\Bigl[\int \bigl|1 + \beta v(y - \sqrt{n}\,v)\bigr|\varphi(y - \sqrt{n}\,v)\mrphish(w - \lambda y) B(\lambda y, w - \lambda y)\,dy\Bigr] dw ,
\]
so \(\sqrt{\varphi_r^{\flat}(v)}\,|Q(\beta v)| \le r\,\bigl(\mathcal{K}[\,|g|\sqrt{\varphi}\,]\bigr)(v)\), and \(\||g|\sqrt{\varphi}\|_{L^2(dw)} = \|g\|_{L^2(\gamma)}\).
\end{proof}

The change of variables removes the unknown \(g(v)\) from the Gaussian factors of the kernel at the cost of the flat top of \(\varphi_r^\flat\) and the factor \((1 - r\sqrt{n})^{-1/2}\), which is at most \(1.06\) at the radii of Table~\ref{mr:tab:radii}.

\begin{proof}[Proof of Theorem~\ref{mr:thm:criterion}]
Let \(g \in \mathcal{W}\), \(\|g\|_{\mathcal{W}} \le r\). By Lemma~\ref{mr:lem:split} and (F3), in \(L^2(\gamma)\),
\[
 \sqrt{n}\,(I - M) g = N(g) - \mathcal{E}(X^* + g), \qquad g = \frac{1}{\sqrt{n}}(I - M)^{-1}\bigl(Q_g + S_g - \mathcal{E}(X^* + g)\bigr).
\]
By Theorem~\ref{nu:thm:upsilon}, \eqref{mr:eq:Sbound} and \eqref{mr:eq:Qbound},
\begin{align*}
 \|g\|_{L^2(\gamma)} &\le \frac{\Upsilon_0(n)}{\sqrt{n}}\Bigl[\bigl(C_S(n) + C_Q(n, r)\bigr) r\,\|g\|_{L^2(\gamma)} + \|\mathcal{E}(X^* + g)\|_{L^2(\gamma)}\Bigr] \\
 &= \chi_n(r)\,\|g\|_{L^2(\gamma)} + \frac{\Upsilon_0(n)}{\sqrt{n}}\,\|\mathcal{E}(X^* + g)\|_{L^2(\gamma)},
\end{align*}
which is \eqref{mr:eq:stability} when \(\chi_n(r) < 1\). If \(X^* + g\) is a symmetric pure-strategy equilibrium, then \(\mathcal{E}(X^* + g) = 0\) everywhere by (F1), because \(X^* + g\) is continuous. Hence \(\|g\|_{L^2(\gamma)} = 0\) and \(g = 0\) by continuity.
\end{proof}

\subsection{Evaluation of the constants}\label{mr:sec:cert}

The constants \(C_S(n)\) and \(\|\mathcal{K}\|\) are a supremum of one-dimensional integrals and the norm of an integral operator with an explicit positive kernel. This subsection states the inequalities by which they are bounded from above; the program that evaluates them is in the companion repository. No quadrature rule with an unsigned error is used: every integral over a bounded set is replaced by a sum over cells of the cell measure times a supremum of the integrand over the cell, and every unbounded set is covered by an analytic majorant.

\subsubsection*{Cell suprema}

The suprema over cells are obtained from four elementary rules.
\begin{itemize}
\item[(R1)] \emph{Linear forms.} The supremum of \(|L|\) for an affine \(L\) over a box is attained at a vertex.
\item[(R2)] \emph{Oscillation.} By Lemma~\ref{mr:lem:osc}, over \(s \in [s_0, s_1]\) and \(z\) in an interval not containing \(0\) in its interior, \(\sup a(s, z) = a(s^\circ, z^\circ)\), where \(z^\circ\) is the endpoint of larger modulus and \(s^\circ\) is the point of \([s_0, s_1]\) closest to \(-z^\circ/2\). Since \(a_2(s; z, z') = a(s + z', z - z')\), the same rule applies to \(a_2\), the supremum over \((z, z')\) in a product of intervals being attained at one of the two pairs of endpoints with largest separation.
\item[(R3)] \emph{Mean value.} For a \(C^1\) function \(f\) on a box with centre \(x_c\) and side lengths \(h_i\), \(\sup |f| \le |f(x_c)| + \frac{1}{2}\sum_i h_i \sup |\partial_i f|\). This is used for the polynomial \(p\) of \eqref{mr:eq:p}, for the cubic in \eqref{mr:eq:Phi} (which is affine in \((s, \eta)\) at fixed \(z + \lambda n\eta\), so that only this variable needs the rule), and for \(1 + \beta v(y - \sqrt{n}\,v)\).
\item[(R4)] \emph{Gaussian exponents.} For a convex \(C^1\) function \(E\) on a box, \(\inf E \ge E(x_c) - \frac{1}{2}\sum_i h_i |\partial_i E(x_c)|\). This is applied to \(E = \frac{1}{4}(|v| - r\sqrt{n})_+^2 + \frac{1}{2}(y - \sqrt{n}\,v)^2\) and to \(E = \frac{n + 1}{2}(|w - \lambda y| - \mrmub)_+^2\); the factor \(e^{w^2/4}\) from \(1/\sqrt{\varphi(w)}\) is expanded around the cell centre, which adds \(h_w^2/16\) to the exponent.
\end{itemize}
Gaussian masses of cells are computed from the error function and not from a supremum of the density.

\subsubsection*{The constant \texorpdfstring{\(C_S\)}{C\_S}}

The function \(\sigma_n\) is even. On \([0, X_0]\) with \(X_0 = 300\) it is bounded on cells in \(x\) by sums over cells in \(\xi \in [-\Xi, \Xi]\), \(\Xi = 9.5\,\tau\), with (R1) for \(\br{c x + \xi}\) and (R3) for \(p\); the part \(|\xi| > \Xi\) is bounded by the Cauchy-Schwarz inequality. For \(|x| \ge X_0\) and \(\epsilon = \frac{1}{8}\), splitting at \(|\xi| = \epsilon c|x|\), using \(q_1 q_2 \le 0\) in the second moment of \(p\), and bounding the first Gaussian tail via the Mills-ratio inequality \(\Pr(|\xi| > a) \le \frac{2\tau}{a\sqrt{2\pi}} e^{-a^2/(2\tau^2)} \le e^{-a^2/(2\tau^2)}\) (valid for \(a/\tau \ge \sqrt{2/\pi}\); here \(\epsilon c|x|/\tau \ge 21.65\) on \(|x| \ge X_0\) for all \(n \ge 1\)) gives
\begin{equation}\label{mr:eq:xtail}
\begin{aligned}
 \sigma_n(x) &\le |b_1|\Bigl(\frac{1}{(1 - \epsilon) c|x|} + e^{-\epsilon^2 c^2 x^2/(2\tau^2)}\Bigr) + \frac{1}{(1 - \epsilon)^2 c^2}\Bigl(|q_2|\,\E|\xi| + \frac{|q_0| + \sqrt{2}\,|q_3|\tau^2}{|x|} + \frac{|q_1|\E|\xi|}{x^2}\Bigr) \\
 &\quad + 2\sqrt{x^2 q_0^2 + q_1^2\tau^2 + x^4 q_2^2\tau^2 + 2 x^2 q_3^2\tau^4}\;e^{-\epsilon^2 c^2 x^2/(4\tau^2)},
\end{aligned}
\end{equation}
and the right-hand side is decreasing in \(|x|\) for \(|x| \ge X_0\). For every \(n\) in Table~\ref{mr:tab:radii} its value at \(X_0\) is below the supremum over \([0, X_0]\).

\subsubsection*{Global majorants}

\begin{lemma}[majorants]\label{mr:lem:major}
Assume \eqref{mr:eq:H}. Put \(l_1 := \sqrt{n} + n^2 r\) and \(\Gamma(x) := r(l_1|x| + l_2 x^2)\). Then for all \(s, z, z'\)
\[
 \widehat{G}(s, z) \le \Gamma(z), \qquad \Delta\bar{G}(s; z, z') \le \Gamma(z) + \Gamma(z'),
\]
and with \(I_\Gamma := \int e^{\Gamma}\mrphish\), \(\bar{g}_* := I_\Gamma\) and \(\bar{\varepsilon}_* := e^{\bar{g}_*}\int (|z| + \mrmub) e^{\Gamma(z)}\mrphish(z)\,dz\), which are finite,
\begin{equation}\label{mr:eq:Bstar}
 B(\lambda y, z) \le B_*(y, z) := \frac{n}{2}\,e^{\Gamma(z)} I_\Gamma\Bigl[n\lambda\kappa_*\bigl(1 + (n + 1)\hat{z}^2\bigr) + n\hat{z} + \frac{\hat{z}\,\kappa_*}{r} + \frac{\bar{\varepsilon}_*\kappa_*}{r} + n\hat{z}|z|\Bigr],
\end{equation}
where \(\hat{z} := |z| + \mrmub\) and \(\kappa_* := \frac{|y|}{n + 1} + \sqrt{n}\,|z| + n r\). Moreover \(B_*(y, z) \le c_P\,e^{\Gamma(z)} I_\Gamma\,(1 + |y|)(1 + |z|)^3\) with
\[
 c_P := \frac{n}{2}\Bigl[n\lambda\sqrt{n}\,(n + 1)(1 + \mrmub)^2 + n(1 + \mrmub) + \frac{(1 + \mrmub)\sqrt{n}}{r} + \frac{\bar{\varepsilon}_*\sqrt{n}}{r} + n(1 + \mrmub)\Bigr].
\]
\end{lemma}

\begin{proof}
By \eqref{mr:eq:osc}, \(n|\ell(s, z)|\,a(s, z) \le \sqrt{n}\,|s| a + n^{3/2}|z| a \le \sqrt{n}(|z| + z^2) + n^{3/2} z^2\), which gives the first bound. For the second, bound the first argument of the minimum in \eqref{mr:eq:DG} using \(a_2 \le a(s, z) + a(s, z')\), \(n|\ell(s, z)| a(s, z') \le \sqrt{n}(|z'| + z'^2) + n^{3/2}|z||z'|\), \(|z - z'||z'| \le |z||z'| + z'^2\) and \(|z||z'| \le \frac{1}{2}(z^2 + z'^2)\); the coefficients of \(z^2\) and of \(z'^2\) are then both at most \(r(\sqrt{n} + 2 n^{3/2} + n^2 r) = r l_2\). Finiteness of the integrals follows from \(r l_2 < \frac{n + 1}{2}\). The bound \eqref{mr:eq:Bstar} follows term by term from \eqref{mr:eq:B}, \(D \le e^{\Gamma(z)} I_\Gamma - 1\), \(I_\Gamma \ge 1\), \(\bar{\varepsilon} \le \bar{\varepsilon}_*\), \(a \le |z|\), \(|\ell| \le \frac{|y|}{n + 1} + \sqrt{n}|z|\) and \(\Phi_{\mathrm{tr}} \le \lambda(|\ell| + n r)(1 + (n + 1)\hat{z}^2) + \hat{z}\). The last statement uses \(\kappa_* \le \sqrt{n}(1 + |y|)(1 + |z|)\) and \(\hat{z} \le (1 + \mrmub)(1 + |z|)\).
\end{proof}

The majorant \(\Gamma\) also bounds the parts of the integrals \eqref{mr:eq:D} and \eqref{mr:eq:eps} outside the grid: for \(Z > \mrmub\), \(\int_{|z'| > Z} (e^{\Delta\bar{G}} - 1)\mrphish\,dz' \le e^{\Gamma(z)}\int_{|z'| > Z} e^{\Gamma}\mrphish\), and \(\int_Z^\infty e^{-a_0 t^2 + b_0 t}\,dt \le e^{-a_0 Z^2 + b_0 Z}/(2 a_0 Z - b_0)\) when \(2 a_0 Z > b_0\).

\subsubsection*{The operator norm: matrix majorant, Schur's test and tails}

Write \(\mathcal{K} = \mathcal{A}\mathcal{R}\), where \(\mathcal{A}\) has the kernel \(k_{\mathcal{A}}(v, y) := \sqrt{\varphi_r^\flat(v)}\,|1 + \beta v(y - \sqrt{n}\,v)|\,\varphi(y - \sqrt{n}\,v)\) and \(\mathcal{R}\) the kernel \(k_{\mathcal{R}}(y, w) := \mrphish(w - \lambda y) B(\lambda y, w - \lambda y)/\sqrt{\varphi(w)}\). With the weight \(\omega(y) := e^{-y^2/(2(n + 1))}\), the operators \(\mathcal{A}' := \mathcal{A}\,\omega^{-1/2}\) and \(\mathcal{R}' := \omega^{1/2}\mathcal{R}\), with kernels \(k_{\mathcal{A}}'\) and \(k_{\mathcal{R}}'\), are Hilbert-Schmidt and \(\mathcal{K} = \mathcal{A}'\mathcal{R}'\). Let \(P_V\), \(P_W\) be the restrictions to \([-L, L]\) in \(v\) and \(w\), and \(P_Y\) the restriction to \([-L_y, L_y]\) in \(y\).

\begin{lemma}[matrix majorant]\label{mr:lem:matrix}
Let \((V_i)\), \((Y_m)\), \((W_j)\) be partitions of \([-L, L]\), \([-L_y, L_y]\), \([-L, L]\) into intervals, and let \(A^\sharp_{im} \ge \sup_{V_i \times Y_m} k_{\mathcal{A}}\), \(R^\sharp_{mj} \ge \sup_{Y_m \times W_j} k_{\mathcal{R}}\). Let \(\mathsf{M}_{ij} := \sqrt{|V_i||W_j|}\sum_m |Y_m| A^\sharp_{im} R^\sharp_{mj}\). Then, for all positive vectors \(\mathsf{p}, \mathsf{q}\),
\[
 \|P_V\mathcal{A} P_Y\mathcal{R} P_W\| \le \|\mathsf{M}\|_{2} \le \sqrt{\max_i \frac{(\mathsf{M}\mathsf{q})_i}{\mathsf{p}_i}\cdot\max_j \frac{(\mathsf{M}^{\!\top}\mathsf{p})_j}{\mathsf{q}_j}}\,.
\]
\end{lemma}

\begin{proof}
On \(V_i \times W_j\) the kernel of \(P_V\mathcal{A} P_Y\mathcal{R} P_W\) is at most \(\sum_m |Y_m| A^\sharp_{im} R^\sharp_{mj}\). An integral operator with a nonnegative kernel is dominated in norm by the operator with a larger kernel, and the operator with the piecewise constant kernel acts on cell averages through \(\mathsf{M}\). The second inequality is Schur's test for a nonnegative matrix.
\end{proof}

The table \(R^\sharp\) requires \(\sup B\) over cells in \((s, z)\). These suprema are tabulated for \(s \ge 0\) from \eqref{mr:eq:D} to \eqref{mr:eq:B} with (R1) to (R3); the symmetry \(B(-s, -z) = B(s, z)\) gives \(s < 0\), and \(B_*\) is used where \(|z|\) exceeds the range of the table. The vectors \(\mathsf{p}, \mathsf{q}\) are approximate singular vectors of \(\mathsf{M}\) obtained by power iteration; the inequality of Lemma~\ref{mr:lem:matrix} holds for any positive vectors, so no accuracy of the iteration is assumed.

\begin{lemma}[tails]\label{mr:lem:tails}
\begin{align*}
 \|\mathcal{K}\| &\le \|P_V\mathcal{A} P_Y\mathcal{R} P_W\| + \bigl(\|(I - P_V)\mathcal{A}'\|_{\HS} + \|\mathcal{A}'(I - P_Y)\|_{\HS}\bigr)\|\mathcal{R}'\|_{\HS} \\
 &\quad + \|\mathcal{A}'\|_{\HS}\,\|\mathcal{R}'(I - P_W)\|_{\HS},
\end{align*}
and for parameters \(\epsilon, \epsilon_y, \epsilon_z > 0\),
\begin{align*}
 k_{\mathcal{A}}'(v, y)^2 &\le C_a\exp\bigl(-\mathsf{a} v^2 - 2\mathsf{b} v u - \mathsf{c} u^2\bigr), \qquad u = y - \sqrt{n}\,v, \\
 &\mathsf{a} = \tfrac{1}{2(n + 1)} - 2\epsilon, \quad \mathsf{b} = -\tfrac{\sqrt{n}}{2(n + 1)}, \quad \mathsf{c} = \tfrac{2n + 1}{2(n + 1)} - \epsilon, \\
 &C_a = \tfrac{2}{(2\pi)^{3/2}}\Bigl(1 + \tfrac{1}{n(e\epsilon)^2}\Bigr) e^{r^2 n/(4\epsilon)}, \\
 k_{\mathcal{R}}'(y, w)^2 &\le C_R\exp\bigl(-\mathsf{A} y^2 - 2\mathsf{B} y z - \mathsf{C} z^2\bigr), \qquad z = w - \lambda y, \\
 &\mathsf{A} = \tfrac{1}{2(n + 1)^2} - \epsilon_y, \quad \mathsf{B} = -\tfrac{\lambda}{2}, \quad \mathsf{C} = n + \tfrac{1}{2} - 2 r l_2 - 2\epsilon_z, \\
 &C_R = \tfrac{n + 1}{\sqrt{2\pi}}\,I_\Gamma^2 c_P^2\Bigl(2 + \tfrac{2}{e\epsilon_y}\Bigr) 32\Bigl(1 + \tfrac{27}{(e\epsilon_z)^3}\Bigr)\exp\Bigl(\tfrac{(2(n + 1)\mrmub + 2 r l_1)^2}{4\epsilon_z}\Bigr).
\end{align*}
\end{lemma}

\begin{proof}
The first inequality is the decomposition
\[
 \mathcal{A}'\mathcal{R}' - P_V\mathcal{A}' P_Y\mathcal{R}' P_W = (I - P_V)\mathcal{A}'\mathcal{R}' + P_V\mathcal{A}'(I - P_Y)\mathcal{R}' + P_V\mathcal{A}' P_Y\mathcal{R}'(I - P_W).
\]
For \(k_{\mathcal{A}}'\) use \(\varphi_r^\flat(v) \le (2\pi)^{-1/2} e^{-v^2/2 + r\sqrt{n}|v|}\), \(e^{c_0|x|} \le e^{c_0^2/(4\epsilon) + \epsilon x^2}\), \(x^2 \le e^{\epsilon x^2}/(e\epsilon)\) and \((1 + \beta v u)^2 \le 2 + 2\beta^2 v^2 u^2\). For \(k_{\mathcal{R}}'\) use Lemma~\ref{mr:lem:major} and
\begin{gather*}
 \frac{\omega(y)}{\varphi(w)} = \sqrt{2\pi}\exp\Bigl(-\frac{y^2}{2(n + 1)^2} + \lambda y z + \frac{z^2}{2}\Bigr), \qquad \mrphish(z)^2 \le \frac{n + 1}{2\pi} e^{-(n + 1) z^2 + 2(n + 1)\mrmub|z|}, \\
 (1 + |y|)^2 \le \Bigl(2 + \frac{2}{e\epsilon_y}\Bigr) e^{\epsilon_y y^2}, \qquad (1 + |z|)^6 \le 32(1 + z^6) \le 32\Bigl(1 + \frac{27}{(e\epsilon_z)^3}\Bigr) e^{\epsilon_z z^2}.
\end{gather*}
\end{proof}

The bounds of Lemma~\ref{mr:lem:tails} are useful when the two quadratic forms are positive definite. For a positive definite form,
\[
 \iint e^{-\mathsf{a} x^2 - 2\mathsf{b} x y - \mathsf{c} y^2}\,dx\,dy = \frac{\pi}{\sqrt{\mathsf{a}\mathsf{c} - \mathsf{b}^2}}, \qquad \iint_{|x| > L} e^{-\mathsf{a} x^2 - 2\mathsf{b} x y - \mathsf{c} y^2}\,dx\,dy \le \sqrt{\frac{\pi}{\mathsf{c}}}\;\frac{e^{-d L^2}}{d L}, \quad d = \mathsf{a} - \frac{\mathsf{b}^2}{\mathsf{c}};
\]
the regions \(|y| > L_y\) and \(|w| > L\) are of this type after a linear change of variables of determinant one. These expressions are evaluated in 40-digit arithmetic with \(\epsilon = \frac{1}{40(n + 1)}\), \(\epsilon_y = \frac{1}{20(n + 1)^2}\) and \(\epsilon_z \le \frac{1}{4}\); positive definiteness is checked for each row of Table~\ref{mr:tab:radii}, and \(L\), \(L_y\) are chosen so that the three tail terms sum to less than \(2\times 10^{-4}\). The crude constants \(C_a\), \(C_R\) only affect the size of the boxes.

\subsubsection*{Arithmetic and result}

The certified quantities are sums and products of nonnegative double-precision numbers. Each tabulated array (the cell masses, \(\bar{g}\), \(\bar{\varepsilon}\), \(D\), \(B\), \(A^\sharp\), \(R^\sharp\), \(\mathsf{M}\)) and each of \(\Upsilon_0\), \(C_S\), the Schur bound, \(C_Q\) and \(\chi_n\) is multiplied by \(1 + 10^{-9}\); each supremum of the modulus of a linear form is increased by \(10^{-11}\); each difference of two values of \(\mrasinh\) is multiplied by \(1 + 4\times 10^{-15}\) and increased by \(10^{-15}\). The bound \(\Upsilon_0(n)\) is evaluated in interval arithmetic with 30 digits and the tails in 40-digit arithmetic. The inflation exceeds the accumulated rounding error of IEEE double-precision arithmetic in these computations by several orders of magnitude, while the margins \(1 - \chi_n(r_n)\) in Table~\ref{mr:tab:radii} are at least \(0.05\). The computation is therefore an upper bound under the usual model of floating-point arithmetic with faithfully rounded elementary functions. It is not carried out in a formally verified interval library, and that level of assurance is not claimed.

\begin{table}[!htbp]\centering\small
\caption{Constants of Theorem~\ref{mr:thm:radii}. \(\|\mathsf{M}\|\) is the Schur bound of Lemma~\ref{mr:lem:matrix}; the analytic tail of Lemma~\ref{mr:lem:tails} is below \(1.9\times 10^{-4}\) in every row. Entries other than \(r_n\sqrt{n}\) are upper bounds, rounded up. The last column is the radius of Theorem~\ref{nu:thm:main} from Table~\ref{nu:tab:radii} (not tabulated there for \(n = 6, 8\)).}\label{mr:tab:radii}
\begin{tabular}{@{}rrrrrrrrr@{}}
\toprule
\(n\) & \(r_n\) & \(r_n\sqrt{n}\) & \(\Upsilon_0(n)\) & \(C_S(n)\) & \(\|\mathsf{M}\|\) & \(C_Q(n, r_n)\) & \(\chi_n(r_n)\) & \(r_{\mathrm{uniq}}(n)\) \\
\midrule
1 & 0.10 & 0.1000 & 2.168497 & 0.37440 & 3.76294 & 3.96659 & 0.94134 & \(2.98\times 10^{-6}\) \\
2 & 0.045 & 0.0636 & 3.000001 & 0.89625 & 8.62638 & 8.91485 & 0.93657 & \(5.45\times 10^{-6}\) \\
3 & 0.025 & 0.0433 & 4.051957 & 1.64823 & 13.53919 & 13.84232 & 0.90597 & \(6.69\times 10^{-6}\) \\
4 & 0.016 & 0.0320 & 5.181261 & 2.58850 & 19.58996 & 19.91123 & 0.93262 & \(6.99\times 10^{-6}\) \\
5 & 0.011 & 0.0246 & 6.448557 & 3.58718 & 25.14501 & 25.46022 & 0.92147 & \(6.69\times 10^{-6}\) \\
6 & 0.008 & 0.0196 & 7.978359 & 4.60943 & 31.46699 & 31.78005 & 0.94821 & \\
8 & 0.0044 & 0.0124 & 11.897012 & 6.69149 & 43.84799 & 44.12354 & 0.94046 & \\
10 & 0.0026 & 0.0082 & 17.021551 & 8.79787 & 58.30858 & 58.54996 & 0.94254 & \(3.23\times 10^{-6}\) \\
\bottomrule
\end{tabular}
\end{table}

\begin{proof}[Proof of Theorem~\ref{mr:thm:radii}]
For each row, \eqref{mr:eq:H} holds, the computation returns the upper bounds of Table~\ref{mr:tab:radii} by Lemmas~\ref{mr:lem:shift}, \ref{mr:lem:major}, \ref{mr:lem:matrix} and~\ref{mr:lem:tails}, and \(\chi_n(r_n) < 1\). Theorem~\ref{mr:thm:criterion} applies.
\end{proof}

The grids are: cells of width \(0.01\) (for \(n \le 3\)) or \(0.0125\) in \(v\), \(w\) and \(z\) on \(|v|, |w| \le \sqrt{22(2n + 1)}\), cells of width at most \(0.025\) in \(y\), and cells of width \(0.25\) beyond, up to \(L\) between \(36\) and \(63\). The Hilbert-Schmidt norm of the same matrix \(\mathsf{M}\) is larger than its Schur bound by a factor between \(1.44\) (at \(n = 1\)) and \(3.33\) (at \(n = 10\)), which is the gain from Schur's test.

\subsection{Slack and limits of the estimate}

\begin{remark}[size of the slack]\label{mr:rem:slack}
For thirteen explicit perturbations of norm \(r_n\) (among them \(\tanh\), rational, Gaussian and oscillating profiles, and random sign patterns for \(g''\) that saturate the third constraint of \eqref{nu:eq:Ws}), plain quadrature gives \(\|N(g)\|_{L^2(\gamma)}/(r_n\|g\|_{L^2(\gamma)})\) between \(0\) and \(0.18\) for \(n = 1\), at most \(0.39\) for \(n = 2\), \(0.56\) for \(n = 3\), \(0.83\) for \(n = 5\) and \(1.39\) for \(n = 10\), against the certified \(C_S + C_Q\) of \(4.4\), \(9.9\), \(15.5\), \(29.1\) and \(67.4\). On the same examples the pointwise bound of Lemma~\ref{mr:lem:kernel}, integrated against \(|g|\), exceeds \(|\rho_g|\) by a factor of at least \(9\). These are observations on examples and not bounds. They indicate that the true radius is larger than the certified one, and they locate the loss: the kernel bound takes absolute values inside the \(w\)-integral, so the cancellation between \(g(w)\) and its posterior mean in the second cumulant of Bayes' rule is used only through the exact translation of Lemma~\ref{mr:lem:posterior}. The translation term itself, which carries the factor \(n^2/2\) in \eqref{mr:eq:B}, integrates to zero against a constant \(g\) but is bounded in absolute value.
\end{remark}

\begin{remark}[dependence on \(n\)]\label{mr:rem:n}
The tilt of the posterior is governed by \(n^{3/2} z\,g\) with \(z\) of size \((n + 1)^{-1/2}\), so that \(g\) acts at the scale \(1/n\), and \(\|(I - M)^{-1}\| \ge n + 1\). A radius proportional to \(n^{-2}\) is therefore the natural outcome of an argument of this type; the certified values of \(n^2 r_n\) are \(0.10\), \(0.18\), \(0.23\), \(0.26\), \(0.28\), \(0.29\), \(0.28\) and \(0.26\). The value at \(n = 10\) is affected by \(\Upsilon_0(10) = 17.02\), while the norm computed numerically in Table~\ref{nu:tab:radii} is \(11.60\).
\end{remark}

\begin{remark}[what would enlarge the radius]\label{mr:rem:enlarge}
(a) A certified value of \(\|(I - M)^{-1}\|\) in place of \(\Upsilon_0(n)\) would gain \(7\%\) at \(n = 1\) and \(47\%\) at \(n = 10\), by the numerical values of Table~\ref{nu:tab:radii}. (b) The inverse is large only on the constant mode; a bound on the projection of \(N(g)\) on constants, separate from the rest, would reduce the effective constant. (c) Lemma~\ref{mr:lem:kernel} could keep the centred factor \(g(w) - g(\lambda y)\) in \(L^2\) form through a Hardy-type inequality in a Sobolev norm, where \((I - M)^{-1}\) is also bounded; this would also use the cancellation of the translation term. None of these is carried out here.
\end{remark}
\par\endgroup

% ===== module mt: loss saturation with n identical insiders (section of Appendix C) =====
\begingroup
\providecommand{\E}{}\renewcommand{\E}{\mathbb{E}}
\providecommand{\Var}{}\renewcommand{\Var}{\operatorname{Var}}
\providecommand{\Cov}{}\renewcommand{\Cov}{\operatorname{Cov}}
\providecommand{\id}{}\renewcommand{\id}{\mathrm{id}}

\section{Global uniqueness: the saturation argument with \texorpdfstring{\(n\)}{n} insiders}\label{mt:sec:mt}

\citet{monteirotourky2026} prove that the one-period Gaussian model with one insider has a single equilibrium: equilibrium forces the noise traders' expected loss up to a universal bound that only an affine strategy attains. This section asks whether the same mechanism decides uniqueness among symmetric equilibria of \(n \ge 2\) identically informed insiders. It does not, and the failure can be located exactly. The universal bound is strict in every symmetric equilibrium with \(n \ge 2\) (Proposition~\ref{mt:prop:nosat}), revealed preference no longer orders the strategy (Proposition~\ref{mt:prop:rp}), and the envelope identity acquires a strategic term. A substitute for the envelope step exists: along every continuous symmetric equilibrium a power-weighted aggregate order obeys a conservation law, which gives a sharp inequality between the loss and the second moment of the aggregate order, with equality only at the linear equilibrium (Theorem~\ref{mt:thm:main}). For \(n = 1\) the inequality is the saturation step of \citet{monteirotourky2026}, under the additional assumption of continuity. For \(n \ge 2\) the second moment remains in the inequality, and Bayesian pricing alone admits no matching upper bound (Proposition~\ref{mt:prop:noclose}). Global uniqueness among symmetric equilibria is equivalent to one inequality between three moments (Corollary~\ref{mt:cor:equiv}). That inequality is not proved, and global uniqueness for \(n \ge 2\) remains open.

\subsection{Setting}

Normalized units are used: \(v \sim \gamma\) and \(u \sim \mathcal{N}(0, 1)\) are independent, \(\varphi\) is the standard normal density, and \(X\) is a Borel strategy used by each of the \(n \ge 1\) insiders. The \emph{aggregate order} is
\[
 \Psi := n X, \qquad y := \Psi(v) + u .
\]
Bayesian pricing depends on \(X\) only through \(\Psi\). With \(P := P_X\) and \(\mu_{X, y}\) as in Lemma~\ref{nu:lem:bayes-smooth}, put \(F(x) := \E_u[P(x + u)]\), let \(\hat{v} := P(y) = \E[v \mid y]\) be the price, and write
\[
 \Gamma := \E[u\,\hat{v}], \qquad m := \E[\hat{v}^2], \qquad D := \E[(v - \hat{v})^2] = 1 - m, \qquad q(v) := F'(\Psi(v)).
\]
\(\Gamma\) is the noise traders' expected loss, finite because \(u\) and \(\hat{v}\) are square integrable, and \(D\) is the residual variance of the value. A \emph{symmetric equilibrium strategy} is a symmetric pure-strategy equilibrium in the sense of Section~\ref{nu:sec:setting}; in the present notation, \(X(v)\) maximizes \(x \mapsto x\bigl(v - F(x + (n - 1) X(v))\bigr)\) for \(\gamma\)-almost every \(v\). \citet{monteirotourky2026} require the maximization for every \(v\) and treat \(n = 1\); their statements used below concern Borel strategies and are applied to \(\Psi\). The linear equilibrium is \(\Psi^*(v) = \sqrt{n}\,v\), with \(P^*(y) = \lambda y\), \(\Gamma^* = \lambda = \sqrt{n}/(n + 1)\) and \(D^* = 1/(n + 1)\). Throughout,
\[
 G_n(x) := F(x) + \frac{x}{n}\,F'(x), \qquad \theta_n := \frac{n - 1}{n + 1}, \qquad K_n := \frac{n^{2n/(n+1)}}{(n + 1)^2}.
\]
In this section \(\Gamma\), \(D\), \(R\), \(m\), \(q\), \(h\), \(G_n\) and \(\Lambda\) have the meanings given here.

\subsection{What extends without change}

The parts of the argument of \citet{monteirotourky2026} that concern Bayesian pricing only are statements about the map \(\Psi\) and hold for the aggregate order.

\begin{lemma}[first-order condition]\label{mt:lem:foc}
Let \(X\) be a symmetric equilibrium strategy.
\begin{enumerate}
\item \(F\) extends to an entire function, and so does \(G_n\).
\item \(G_n(\Psi(v)) = v\), that is, \(v - F(\Psi(v)) = \tfrac{1}{n}\Psi(v)\,q(v)\), for \(\gamma\)-almost every \(v\), and for every \(v\) if \(X\) is continuous. In particular \(\Psi\) is injective on a set of full measure, and a continuous equilibrium strategy is injective.
\item The profit of one insider of type \(v\) is \(\Pi(v) := X(v)\bigl(v - F(\Psi(v))\bigr) = X(v)^2 q(v) \ge 0\) for \(\gamma\)-almost every \(v\).
\end{enumerate}
\end{lemma}

\begin{proof}
(1) By Lemma~\ref{nu:lem:bayes-smooth}(2), \(|P(y)| \le |y| + C\) for a constant \(C\). Hence \(F(z) = \int P(y)\varphi(y - z)\,dy\) converges locally uniformly for complex \(z\) and is entire. (2) This is \eqref{nu:eq:Eop-stein}, since \(\E_u[u\,P(x + u)] = F'(x)\). If \(\Psi(v_1) = \Psi(v_2)\) for two points at which the identity holds, then \(v_1 = G_n(\Psi(v_1)) = v_2\). (3) The first equality is the definition, the second is (2), and \(\Pi(v) \ge 0\) because \(x = 0\) is admissible.
\end{proof}

\begin{proposition}[universal relations]\label{mt:prop:universal}
Let \(\Psi\) be any Borel function, and let \(v^{(0)} := v\) and \(v^{(1)}\) be conditionally independent and identically distributed given \(y\) \citep[Lemma~2.6]{monteirotourky2026}. Then
\begin{align}
 \Gamma &= \E[q(v)] = \tfrac{1}{2}\,\E\Bigl[\bigl(\Psi(v^{(0)}) - \Psi(v^{(1)})\bigr)\bigl(v^{(0)} - v^{(1)}\bigr)\Bigr], \label{mt:eq:gamma-rep}\\
 \Gamma^2 &\le D\,(1 - D), \label{mt:eq:U1}\\
 \Gamma^2 &\le D\,R, \qquad R := \tfrac{1}{2}\,\E\Bigl[\bigl(\Psi(v^{(0)}) - \Psi(v^{(1)})\bigr)^2\Bigr] = \E[\Var(u \mid y)] \le 1 . \label{mt:eq:U2}
\end{align}
If \(\Gamma \ne 0\), equality holds in \eqref{mt:eq:U1} if and only if \(\Psi\) is Lebesgue-almost everywhere affine, and the same is true of \eqref{mt:eq:U2}. Every affine \(\Psi(v) = b v + a\) has \(\Gamma = b/(1 + b^2)\), \(D = 1/(1 + b^2)\) and \(R = b^2/(1 + b^2)\). In particular \(|\Gamma| \le \tfrac{1}{2}\) for every Borel \(\Psi\), which is the bound of \citet[Proposition~4.1]{monteirotourky2026}.
\end{proposition}

\begin{proof}
The identities \eqref{mt:eq:gamma-rep} are Lemma~3.1 and equation~(5.1) of \citet{monteirotourky2026}, which are proved there for Borel strategies without an equilibrium hypothesis.

For \eqref{mt:eq:U1}, let \(a, c \in \mathbb{R}\). Since \(\E[\hat{v} v] = \E[\hat{v}^2] = m\), \(\E[\hat{v} u] = \Gamma\) and \(\E[u v] = 0\),
\[
 0 \le \E\bigl[(a\hat{v} - v - c u)^2\bigr] = a^2 m - 2 a m + 1 + c^2 - 2 a c\,\Gamma .
\]
With \(c = a\Gamma\) this reads \(a^2(m - \Gamma^2) - 2 a m + 1 \ge 0\) for all \(a\), which holds if and only if \(m^2 \le m - \Gamma^2\). This is \eqref{mt:eq:U1}, and \(D(1 - D) \le \tfrac{1}{4}\) gives \(|\Gamma| \le \tfrac{1}{2}\). If equality holds and \(\Gamma \ne 0\), then \(0 < m < 1\) and the choice \(a = 1/m\), \(c = \Gamma/m\) gives \(\hat{v} = m v + \Gamma u\) almost surely, so that
\[
 P\bigl(\Psi(v) + u\bigr) - \Gamma\bigl(\Psi(v) + u\bigr) = m v - \Gamma\Psi(v) \qquad \text{for Lebesgue-almost every } (v, u).
\]
For almost every \(v\) the left-hand side is, for almost every \(u\), the value at \(\Psi(v) + u\) of the continuous function \(y \mapsto P(y) - \Gamma y\), which is therefore constant. Hence \(m v - \Gamma\Psi(v)\) is almost everywhere equal to that constant and \(\Psi\) is almost everywhere affine.

For \eqref{mt:eq:U2}, \(\tfrac{1}{2}\E[(v^{(0)} - v^{(1)})^2] = \E[\Var(v \mid y)] = D\), and with \(u^{(i)} := y - \Psi(v^{(i)})\) we have \(\Psi(v^{(0)}) - \Psi(v^{(1)}) = u^{(1)} - u^{(0)}\), so \(R = \E[\Var(u \mid y)] \le 1\). The Cauchy-Schwarz inequality in \eqref{mt:eq:gamma-rep} gives \eqref{mt:eq:U2}. If equality holds with \(\Gamma \ne 0\), there is \(\kappa \ne 0\) with \(\Psi(v^{(0)}) - \Psi(v^{(1)}) = \kappa(v^{(0)} - v^{(1)})\) almost surely. The pair \((v^{(0)}, v^{(1)})\) has an everywhere positive density on \(\mathbb{R}^2\), so \(\Psi(v) - \kappa v\) is almost everywhere constant. The affine values follow from Gaussian regression, and they give equality in both inequalities.
\end{proof}

Neither of \eqref{mt:eq:U1} and \eqref{mt:eq:U2} implies the other: for \(\Psi = \tanh\) the first is sharper, for \(\Psi(v) = v + 2\operatorname{sgn}(v)\) the second (Section~\ref{mt:sec:numerics}). The bound \eqref{mt:eq:U1} is an elementary refinement of \(|\Gamma| \le \frac{1}{2}\) and is recorded for use below; no novelty is claimed for it.

\begin{proposition}[accounting identity for the aggregate]\label{mt:prop:acc}
If \(\Psi\) is nondecreasing and \(\Psi(v)\bigl(v - F(\Psi(v))\bigr) \ge 0\) almost surely, then \(\Gamma = \E\bigl[\Psi(v)\bigl(v - F(\Psi(v))\bigr)\bigr]\). In a symmetric equilibrium with nondecreasing \(\Psi\),
\begin{equation}\label{mt:eq:acc}
 \Gamma = n\,\E[\Pi(v)] = \frac{1}{n}\,\E\bigl[\Psi(v)^2 q(v)\bigr] = \E[q(v)] .
\end{equation}
\end{proposition}

\begin{proof}
The first statement is \citet[Proposition~5.1]{monteirotourky2026} applied to the strategy \(\Psi\). In a symmetric equilibrium \(\Psi(v - F(\Psi)) = n\Pi \ge 0\) almost surely by Lemma~\ref{mt:lem:foc}(3), and \(n\Pi = \Psi^2 q/n\).
\end{proof}

\subsection{Where \texorpdfstring{\(n \ge 2\)}{n >= 2} diverges}

\begin{proposition}[the universal bound is not attained]\label{mt:prop:nosat}
Let \(n \ge 1\) and let \(X\) be a symmetric equilibrium strategy such that \(\Psi\) is Lebesgue-almost everywhere affine. Then \(\Psi(v) = \sqrt{n}\,v\) for almost every \(v\). Consequently, for \(n \ge 2\), every symmetric equilibrium has \(|\Gamma| < \tfrac{1}{2}\), and \(\Gamma^* = \sqrt{n}/(n + 1) < \tfrac{1}{2}\).
\end{proposition}

\begin{proof}
Let \(\Psi(v) = b v + a\) almost everywhere. If \(b = 0\), then \(P \equiv 0\), \(F \equiv 0\), and Lemma~\ref{mt:lem:foc}(2) gives \(v = 0\) for almost every \(v\), which is absurd. So \(b \ne 0\), \(F(x) = \lambda_b(x - a)\) with \(\lambda_b = b/(1 + b^2)\), and Lemma~\ref{mt:lem:foc}(2) gives \(v = \lambda_b(\Psi(v) - a) + \lambda_b\Psi(v)/n\) for almost every \(v\). Comparing coefficients, \(\lambda_b b\,(n + 1)/n = 1\) and \(\lambda_b a/n = 0\), that is, \(b^2 = n\) and \(a = 0\). Lemma~\ref{mt:lem:foc}(3) requires \(F' = \lambda_b \ge 0\), so \(b = \sqrt{n}\). If \(|\Gamma| = \tfrac{1}{2}\), then \(D = \frac{1}{2}\) and equality holds in \eqref{mt:eq:U1}, so \(\Psi\) is almost everywhere affine with \(b^2 = 1\) by Proposition~\ref{mt:prop:universal}, which contradicts \(b^2 = n\) when \(n \ge 2\).
\end{proof}

The saturation statement of \citet[Proposition~6.1]{monteirotourky2026}, that equilibrium implies \(\Gamma = \tfrac{1}{2}\), is a statement for \(n = 1\); for the aggregate order with \(n \ge 2\) its conclusion fails. The relevant target is the curve \eqref{mt:eq:U1}, on which every affine strategy lies.

\begin{corollary}[uniqueness as a moment inequality]\label{mt:cor:equiv}
Let \(n \ge 1\). A symmetric equilibrium with \(\Gamma \ne 0\) is the linear equilibrium (up to a null set) if and only if
\begin{equation}\label{mt:eq:target}
 \bigl(\E[u\,\hat{v}]\bigr)^2 \ge \E\bigl[\hat{v}^2\bigr]\,\E\bigl[(v - \hat{v})^2\bigr],
\end{equation}
and if and only if \(\Gamma^2 \ge D R\). Hence the linear equilibrium is the only symmetric equilibrium with \(\Gamma \ne 0\) if and only if every such equilibrium satisfies \eqref{mt:eq:target}.
\end{corollary}

\begin{proof}
Propositions~\ref{mt:prop:universal} and~\ref{mt:prop:nosat}.
\end{proof}

By \eqref{mt:eq:U1} the reverse of \eqref{mt:eq:target} holds for every Borel strategy, so \eqref{mt:eq:target} is an equality statement and no non-affine profile satisfies it; the corollary reformulates the uniqueness question and does not reduce it. For \(n = 1\), \(\Gamma \ge \tfrac{1}{2}\) implies \eqref{mt:eq:target} because \(D(1 - D) \le \tfrac{1}{4}\). For \(n \ge 2\) a lower bound on \(\Gamma\) alone cannot imply \eqref{mt:eq:target}, since the equilibrium value \(\lambda^2 = n/(n + 1)^2\) is below the maximum of \(D(1 - D)\).

\begin{proposition}[two-type inequality]\label{mt:prop:rp}
Let \(X\) be a symmetric equilibrium strategy. For all \(v_1, v_2\) in a set of full \(\gamma\)-measure, with \(\Psi_i := \Psi(v_i)\),
\begin{equation}\label{mt:eq:rp}
 (\Psi_2 - \Psi_1)\Bigl[n\,(v_2 - v_1) + (n - 1)\bigl(F(\Psi_2) - F(\Psi_1)\bigr)\Bigr] \ge 0 .
\end{equation}
\end{proposition}

\begin{proof}
Let \(v_1, v_2\) be points at which the maximization holds, and write \(x_i := X(v_i)\) and \(d := x_2 - x_1\). Type \(v_1\) can submit \(x_1 + n d\), which makes the aggregate order equal to \(\Psi_2\); type \(v_2\) can submit \(x_2 - n d\), which makes it \(\Psi_1\). By optimality,
\[
 x_1\bigl(v_1 - F(\Psi_1)\bigr) \ge (x_1 + n d)\bigl(v_1 - F(\Psi_2)\bigr), \qquad x_2\bigl(v_2 - F(\Psi_2)\bigr) \ge (x_2 - n d)\bigl(v_2 - F(\Psi_1)\bigr).
\]
Adding the two inequalities and collecting terms gives \(d\,[n(v_2 - v_1) + (n - 1)(F(\Psi_2) - F(\Psi_1))] \ge 0\).
\end{proof}

For \(n = 1\) inequality \eqref{mt:eq:rp} is \((\Psi_2 - \Psi_1)(v_2 - v_1) \ge 0\): the strategy is nondecreasing, which is the starting point of \citet[Lemma~2.4]{monteirotourky2026}. For \(n \ge 2\) it says only that \(\Psi\) is comonotone with \(v \mapsto n v + (n - 1) F(\Psi(v))\). An order reversal \(v_1 < v_2\), \(\Psi_1 > \Psi_2\) is compatible with \eqref{mt:eq:rp} whenever \(F(\Psi_1) - F(\Psi_2) \ge \tfrac{n}{n - 1}(v_2 - v_1)\). The reason is that an insider who imitates another type moves the aggregate order by \(n\) times the difference of individual orders while the orders \((n - 1) X(v)\) of the others stay at his own type; the single-crossing structure of \(x v - x F(x)\) is lost. Whether a Borel symmetric equilibrium strategy must be monotone is not decided here. Continuity restores monotonicity by a different route.

\begin{lemma}[continuous equilibria]\label{mt:lem:cont}
Let \(X\) be a continuous symmetric equilibrium strategy. Then:
\begin{enumerate}
\item \(\Psi\) is strictly increasing, \(P'(y) = \Cov_{X, y}(w, \Psi(w)) > 0\) for every \(y\), and \(F' > 0\) on \(\mathbb{R}\);
\item \(\Psi(c) = 0\) for \(c := F(0)\);
\item there is a closed discrete set \(S \subset \mathbb{R}\) such that \(\Psi\) is \(C^\infty\) on \(\mathbb{R} \setminus S\) with \(G_n'(\Psi(v))\,\Psi'(v) = 1\) there, and \(\Psi\) is locally absolutely continuous.
\end{enumerate}
\end{lemma}

\begin{proof}
(1) By Lemma~\ref{mt:lem:foc}(2), \(\Psi\) is continuous and injective, hence strictly monotone. The identity for \(P'\) is \eqref{nu:eq:PX-prime}. The covariance of two strictly monotone functions under a measure with positive density is nonzero, with the sign given by whether they are monotone in the same or in opposite directions. If \(\Psi\) were decreasing, then \(P' < 0\) and \(F'(x) = \E_u[P'(x + u)] < 0\), so Lemma~\ref{mt:lem:foc}(3) would force \(X = 0\) almost everywhere, hence everywhere, contradicting injectivity. Hence \(\Psi\) is increasing, \(P' > 0\), and \(F' > 0\); the identity \(F'(x) = \E_u[P'(x + u)]\) follows from \(F'(x) = \int P(y)(y - x)\varphi(y - x)\,dy\) by integration by parts on \([-\varrho_0, \varrho_0]\), the linear growth of \(P\), and monotone convergence as \(\varrho_0 \to \infty\).

(2) If \(\Psi(c) > 0\), then \(c - F(\Psi(c)) = X(c)\,q(c) > 0\) by Lemma~\ref{mt:lem:foc}(2), so \(F(\Psi(c)) < F(0)\), contradicting \(F' > 0\). The case \(\Psi(c) < 0\) is symmetric.

(3) The image \(I := \Psi(\mathbb{R})\) is an open interval and \(G_n\) is the inverse of \(\Psi\) on \(I\), so \(G_n\) is strictly increasing on \(I\) and \(G_n' \ge 0\) there. As \(G_n\) is entire and not constant, the zero set \(Z\) of \(G_n'\) in \(I\) is discrete in \(I\), and \(S := G_n(Z)\) is closed and discrete in \(\mathbb{R}\). On \(\mathbb{R} \setminus S\) the inverse function theorem applies. A compact interval \([a_0, b_0]\) contains only finitely many points of \(S\); between consecutive ones \(\Psi\) is \(C^1\), and by continuity and monotone convergence \(\Psi(b_0) - \Psi(a_0) = \int_{a_0}^{b_0} \Psi'\).
\end{proof}

For \(n = 1\), \citet{monteirotourky2026} use that the value \(W(v) = \max_x x(v - F(x))\) is convex with \(W' = X\) almost everywhere, which together with \(W = X^2 q\) yields \(\bigl(\sqrt{2W}\bigr)' = (2q)^{-1/2}\). For \(n \ge 2\) the value of one insider depends on \(v\) also through the orders of the others. On \(\mathbb{R} \setminus S\), by Lemma~\ref{mt:lem:foc}(2),
\begin{equation}\label{mt:eq:env}
 \frac{d}{dv}\Bigl[\Psi\bigl(v - F(\Psi)\bigr)\Bigr] = \Psi + \Psi'\bigl(v - F(\Psi) - \Psi q\bigr) = \Psi\Bigl(1 - \frac{n - 1}{n}\,q\,\Psi'\Bigr),
\end{equation}
so that the derivative of \(\sqrt{2\Psi^2 q/n}\) involves the unknown \(\Psi'\). The condition \(G_n(\Psi(v)) = v\) is the first-order condition of the fictitious single-agent problem \(\max_x\{x v - H(x)\}\) with \(H' = G_n\), that is, \(H(x) = \tfrac{1}{n} x F(x) + \tfrac{n - 1}{n}\int_0^x F\), whose value along \(\Psi\) is
\[
 \widetilde{W}(v) = \frac{\Psi(v)^2 q(v)}{n} + \frac{n - 1}{n}\int_0^{\Psi(v)} t\,F'(t)\,dt, \qquad \widetilde{W}' = \Psi \text{ on } \mathbb{R} \setminus S .
\]
For \(n \ge 2\) the nonlocal term \(\int_0^\Psi t F'\) is not a moment of the price, and the accounting identity \eqref{mt:eq:acc} does not evaluate it. In both forms the obstruction is the same: \(G_n\) is not the derivative of the aggregate revenue \(x F(x)\), because each insider internalizes only the fraction \(1/n\) of the price impact of the aggregate order.

\subsection{A conservation law and a sharp inequality}

\begin{theorem}[conservation law and sharp inequality]\label{mt:thm:main}
Let \(n \ge 1\) and let \(X\) be a continuous symmetric equilibrium strategy, \(\Psi = n X\). Define
\[
 h(v) := \Psi(v)\,q(v)^{1/(n+1)} .
\]
\begin{enumerate}
\item \(h\) is locally absolutely continuous, strictly increasing, \(h(F(0)) = 0\), and
\begin{equation}\label{mt:eq:cons}
 h'(v) = \frac{n}{n + 1}\,q(v)^{-n/(n+1)} \qquad \text{for } v \in \mathbb{R} \setminus S .
\end{equation}
\item \(\displaystyle \frac{n}{n + 1}\,\E\bigl[q(v)^{-n/(n+1)}\bigr] \le \Bigl(\E\bigl[\Psi(v)^2 q(v)^{2/(n+1)}\bigr]\Bigr)^{1/2}\).
\item With \(\theta_n = \frac{n - 1}{n + 1}\) and \(K_n = n^{2n/(n+1)}/(n + 1)^2\),
\begin{equation}\label{mt:eq:I}
 \Gamma^2\,\bigl(\E[\Psi(v)^2]\bigr)^{\theta_n} \ge K_n ,
\end{equation}
where for \(n = 1\) the second factor is read as \(1\). Equality holds if and only if \(\Psi(v) = \sqrt{n}\,v\).
\end{enumerate}
\end{theorem}

\begin{proof}
(1) Put \(\sigma := 1/(n + 1)\) and \(\Lambda(x) := x\,F'(x)^{\sigma}\), which is smooth on \(\mathbb{R}\) because \(F' > 0\) (Lemma~\ref{mt:lem:cont}). Since \(n\,G_n' = (n + 1) F' + x F''\),
\[
 \Lambda'(x) = F'(x)^{\sigma - 1}\bigl(F'(x) + \sigma\,x F''(x)\bigr) = \frac{n}{n + 1}\,F'(x)^{-n/(n+1)}\,G_n'(x).
\]
Now \(h = \Lambda \circ \Psi\) is locally absolutely continuous as the composition of a \(C^1\) function with a monotone locally absolutely continuous one, and on \(\mathbb{R} \setminus S\), \(h' = \Lambda'(\Psi)\Psi' = \frac{n}{n + 1} q^{-n/(n+1)}\) by Lemma~\ref{mt:lem:cont}(3). Hence \(h\) is strictly increasing, and \(h(F(0)) = 0\) by Lemma~\ref{mt:lem:cont}(2).

(2) Let \(c = F(0)\), \(N > |c|\), \(T_N(v) := (-N) \vee (v \wedge N)\) and \(h_N := h \circ T_N\). On \([-N, N]\), \(q\) is bounded below by a positive constant, so \(h_N\) is bounded and Lipschitz, and Gaussian integration by parts gives \(\E[h'(v)\mathbf{1}_{\{|v| < N\}}] = \E[v\,h_N(v)] \le (\E[h_N(v)^2])^{1/2} \le (\E[h(v)^2])^{1/2}\); the last step uses that \(h\) is increasing with a zero in \((-N, N)\), so \(|h_N| \le |h|\). Let \(N \to \infty\).

(3) By Lemma~\ref{mt:lem:cont} and Proposition~\ref{mt:prop:acc}, \(q > 0\), \(\E[q(v)] = \Gamma \in (0, \tfrac{1}{2}]\) and \(\E[\Psi(v)^2 q(v)] = n\Gamma\). Jensen's inequality for the convex function \(t \mapsto t^{-n/(n+1)}\) gives \(\E[q^{-n/(n+1)}] \ge \Gamma^{-n/(n+1)}\). For \(n \ge 2\), H\"older's inequality with exponents \(\frac{n + 1}{2}\) and \(\frac{n + 1}{n - 1}\) gives
\[
 \E\bigl[\Psi^2 q^{2/(n+1)}\bigr] = \E\bigl[(\Psi^2 q)^{2/(n+1)}\,(\Psi^2)^{(n-1)/(n+1)}\bigr] \le (n\Gamma)^{2/(n+1)}\,\bigl(\E\Psi^2\bigr)^{\theta_n};
\]
for \(n = 1\) the left-hand side equals \(\Gamma\). Inserting both into (2) and squaring, \(\frac{n^2}{(n + 1)^2}\Gamma^{-2n/(n+1)} \le (n\Gamma)^{2/(n+1)}(\E\Psi^2)^{\theta_n}\), which is \eqref{mt:eq:I}. If equality holds, then equality holds in Jensen's inequality for a strictly convex function, so \(q = \Gamma\) almost surely and, by continuity, everywhere. Then \(F' = \Gamma\) on the interval \(\Psi(\mathbb{R})\), hence on \(\mathbb{R}\) because \(F\) is entire, and Lemma~\ref{mt:lem:foc}(2) shows that \(\Psi\) is affine; Proposition~\ref{mt:prop:nosat} gives \(\Psi(v) = \sqrt{n}\,v\). Conversely the linear equilibrium has \(\Gamma^2(\E\Psi^2)^{\theta_n} = \frac{n}{(n + 1)^2} n^{\theta_n} = K_n\).
\end{proof}

\begin{remark}[the case \(n = 1\) and what is claimed]\label{mt:rem:n1}
For \(n = 1\), \(h = \Psi\sqrt{q} = \pm\sqrt{W}\), \eqref{mt:eq:cons} is the identity for \(\sqrt{2W}\) recalled above up to the factor \(\sqrt{2}\), and \eqref{mt:eq:I} is \(\Gamma \ge \tfrac{1}{2}\), the saturation step of \citet[Proposition~6.1]{monteirotourky2026}, here under the additional assumption of continuity. Their proof needs no such assumption, because for \(n = 1\) monotonicity and the envelope identity come from revealed preference and convexity; at \(n = 1\) the theorem therefore proves less than they do. For \(n \ge 2\) we have not found the conservation law \eqref{mt:eq:cons} or the inequality \eqref{mt:eq:I} in the literature on the one-period model with several insiders; the search was targeted and not exhaustive.
\end{remark}

\begin{corollary}[where a nonlinear equilibrium would have to lie]\label{mt:cor:region}
Let \(n \ge 2\). Every continuous symmetric equilibrium other than the linear one satisfies \(\Gamma^2(\E\Psi^2)^{\theta_n} > K_n\). In particular it has \(\E\Psi^2 > n\) or \(\Gamma > \sqrt{n}/(n + 1)\): the aggregate order has a larger second moment than in the linear equilibrium, or the insiders jointly earn strictly more. Moreover \(D(1 - D)\,(\E\Psi^2)^{\theta_n} > K_n\) and \(\E\Psi^2 > (4 K_n)^{1/\theta_n}\).
\end{corollary}

\begin{proof}
Theorem~\ref{mt:thm:main}(3), \eqref{mt:eq:U1} and \(\Gamma < \tfrac{1}{2}\).
\end{proof}

The conservation law \eqref{mt:eq:cons} is the counterpart of the envelope step: among the products \(\Psi^a q^b\), the differentiated first-order condition \((n + 1) q\Psi' + \Psi q' = n\) eliminates \(\Psi'\) on the line \(a = b(n + 1)\), and \(a = 1\) forces \(b = 1/(n + 1)\). The accounting identity evaluates the moment with \(b = 1\). The two exponents agree if and only if \(n = 1\).

\subsection{Why the chain does not close for \texorpdfstring{\(n \ge 2\)}{n >= 2}}

For \(n = 1\) the equilibrium inequality \(\Gamma \ge \tfrac{1}{2}\) meets the universal inequality \(\Gamma \le \tfrac{1}{2}\). For \(n \ge 2\) the equilibrium inequality \eqref{mt:eq:I} would have to meet a universal upper bound on \(\Gamma^2(\E\Psi^2)^{\theta_n}\), or on the same expression with the variance of \(\Psi\). Among linear strategies \(\Psi = b v\) this expression equals \(b^{2 + 2\theta_n}/(1 + b^2)^2\) and is maximal exactly at \(b^2 = n\), with maximum \(K_n\). Over all strategies there is no bound.

\begin{proposition}[no universal upper bound]\label{mt:prop:noclose}
Let \(n \ge 2\).
\begin{enumerate}
\item For \(\Psi_a(v) = v + a\): \(\Gamma = \tfrac{1}{2}\) and \(\E\Psi_a^2 = 1 + a^2\), so \(\sup_\Psi \Gamma^2(\E\Psi^2)^{\theta_n} = \infty\).
\item For the odd, strictly increasing strategies \(\Psi_A(v) = v + A\operatorname{sgn}(v)\), \(A \ge 0\): \(\Gamma \ge D \ge d_0\), where \(d_0 := \E[\Var(v \mid v + u, \operatorname{sgn} v)] > 0\) does not depend on \(A\), while \(\Var\Psi_A(v) = 1 + 2A\sqrt{2/\pi} + A^2\). Hence \(\sup_\Psi \Gamma^2\,\Var(\Psi(v))^{\theta_n} = \infty\) even among odd increasing strategies.
\end{enumerate}
\end{proposition}

\begin{proof}
(1) is Proposition~\ref{mt:prop:universal}. (2) Since \(\Psi_A - \id\) is nondecreasing, \((\Psi_A(v_0) - \Psi_A(v_1))(v_0 - v_1) \ge (v_0 - v_1)^2\), and \eqref{mt:eq:gamma-rep} gives \(\Gamma \ge \tfrac{1}{2}\E[(v^{(0)} - v^{(1)})^2] = D\). The pair \((y, \operatorname{sgn} v)\) determines and is determined by \((v + u, \operatorname{sgn} v)\), and conditioning on more information does not increase the expected conditional variance, so \(D \ge d_0\). The value \(d_0\) is positive because the conditional law has a density.
\end{proof}

Numerically \(d_0 = 0.2597\), and \(\Gamma^2\Var(\Psi_A)^{\theta_n}/K_n\) exceeds one at \(A = 10\) for \(n = 2\), at \(A = 6\) for \(n = 3\) and at \(A = 3\) for \(n = 5\) (Section~\ref{mt:sec:numerics}). These strategies are not equilibria. They show that the three numbers \((\Gamma, D, \E\Psi^2)\) of a nonlinear equilibrium are not confined to a point by \eqref{mt:eq:U1}, \eqref{mt:eq:U2} and \eqref{mt:eq:I}: the set \(\{K_n(\E\Psi^2)^{-\theta_n} \le \Gamma^2 \le D(1 - D)\}\) has nonempty interior and contains the linear equilibrium on its boundary. To close the argument, optimality must be used once more, to bound the scale of the aggregate order from above.

\begin{remark}[statement of the gap]\label{mt:rem:gap}
By Corollary~\ref{mt:cor:equiv}, global uniqueness among continuous symmetric equilibria for \(n \ge 2\) is equivalent to each of the following, none of which is proved: (a) every such equilibrium satisfies \(\Gamma^2 \ge D(1 - D)\); (b) every such equilibrium satisfies \(\Gamma^2 \ge D R\). It would follow from (c): \(\E\Psi^2 \le n\) together with \(D \le 1/(n + 1)\). Indeed, the Gaussian channel bound \(D \ge 1/(1 + \Var\Psi(v))\) (the mutual information of \(v\) and \(y\) is at most \(\tfrac{1}{2}\ln(1 + \Var\Psi(v))\), and a Gaussian \(v\) cannot be estimated with mean square error below \(e^{-2 I}\) from information \(I\)) then holds with equality, which requires \(\Psi(v)\) to be Gaussian, and a continuous increasing map that carries one Gaussian law to another is affine. Two further identities hold in every continuous symmetric equilibrium and have not been exploited: \(\E[\Psi(v) q(v)] = 0\) and \(\E[v\,\Psi(v) q(v)] = n D\), obtained by integrating Lemma~\ref{mt:lem:foc}(2) against \(1\) and against \(v\), using \(\E[F(\Psi(v))] = \E[\hat{v}] = 0\) and \(\E[v F(\Psi(v))] = \E[v\hat{v}] = m\). In terms of the law \(\nu\) of the aggregate informed order \(\Psi(v)\) and the map \(G_n\), Lemma~\ref{mt:lem:foc} says that \(G_n\) pushes \(\nu\) forward to \(\gamma\), with \(F = T_\nu G_n\) for the Markov operator \(T_\nu f(a) := \E[\E[f(a') \mid a' + u'] \mid a]\) of the channel \(a \mapsto a + u\); the linear equilibrium is \(\nu = \mathcal{N}(0, n)\), \(G_n(a) = a/\sqrt{n}\). We have not found a monotonicity, transport or entropy argument that closes this system for \(n \ge 2\). For Borel strategies the monotonicity question after Proposition~\ref{mt:prop:rp} is open as well, and asymmetric and mixed equilibria are not addressed.
\end{remark}

\subsection{Numerical checks and numerical evidence}\label{mt:sec:numerics}

The following evaluations use quadrature in double precision (two independent implementations in the companion repository). They check formulas and play no role in the proofs.
\begin{enumerate}
\item At the linear equilibrium for \(n \in \{1, 2, 3, 5, 10\}\): \(\Gamma = \sqrt{n}/(n + 1)\), \(D = 1/(n + 1)\), \(\Gamma^2 = D(1 - D) = D R\), the accounting identity and \(\Gamma^2(\E\Psi^2)^{\theta_n} = K_n\) hold to \(2\times 10^{-15}\).
\item For eight non-equilibrium strategies (affine, bounded, cubic, discontinuous, even, non-monotone) the two expressions in \eqref{mt:eq:gamma-rep} agree to six digits, and \(D(1 - D) - \Gamma^2\), \(D R - \Gamma^2\) and \(D - 1/(1 + \Var\Psi)\) are nonnegative, vanishing to \(10^{-15}\) in the affine cases. For \(\tanh\) the slacks of \eqref{mt:eq:U1} and \eqref{mt:eq:U2} are \(0.0086\) and \(0.0195\); for \(v + 2\operatorname{sgn}(v)\) they are \(0.1182\) and \(0.0196\). In a second set of twenty profiles no violation of \eqref{mt:eq:U1} or \eqref{mt:eq:U2} occurs, and the sixteen non-affine profiles with \(\Gamma \ne 0\) have slack in \eqref{mt:eq:U1} between \(1.5\times 10^{-3}\) and \(0.125\).
\item For \(\Psi_A\): \(d_0 = 0.259731\); at \(A = 10\), \(\Gamma = D = 0.259730\) and \(\Gamma^2\Var(\Psi_A)^{\theta_n}/K_n = 1.18,\ 2.25,\ 3.97\) for \(n = 2, 3, 5\).
\item The conservation law \eqref{mt:eq:cons} and the envelope formula \eqref{mt:eq:env} are calculus identities for any smooth \(F\) with \(F' > 0\) and \(G_n' > 0\) and \(\Psi := G_n^{-1}\). For three such functions \(F\) and \(n \in \{1, 2, 3, 5, 10\}\), central differences reproduce both to \(3\times 10^{-9}\), and the inequality of Theorem~\ref{mt:thm:main}(2) holds with positive slack in all fifteen cases.
\item The algebraic identity behind \eqref{mt:eq:rp} holds to \(10^{-13}\) on \(10^4\) random draws.
\end{enumerate}

\begin{numresult}[search for nonlinear symmetric equilibria]\label{mt:num:search}
For \(n \in \{2, 3, 5\}\), the damped iteration \(\Psi_{j + 1} = \tfrac{1}{2}\Psi_j + \tfrac{1}{2} G_{n, j}^{-1}\), where \(G_{n, j}\) is the function \(G_n\) computed from \(\Psi_j\), was run for at most \(60\) steps from six nonlinear odd initial profiles (a cubic, a saturating \(\tanh\) profile, a smoothed step, a sinusoidal perturbation of the linear profile, a kinked piecewise linear profile and a flattened saturating profile). In all eighteen runs the iterates approach the linear equilibrium: the final \(L^2(\gamma)\) distance to \(\sqrt{n}\,v\) lies between \(6.9\times 10^{-7}\) and \(4.4\times 10^{-5}\), and the root mean square residual of the first-order condition between \(1.7\times 10^{-7}\) and \(7.2\times 10^{-6}\). No nonlinear symmetric equilibrium was found.
\end{numresult}

This is numerical evidence on eighteen runs of one iteration scheme among continuous odd profiles. It does not prove \eqref{mt:eq:target} for equilibria, and it says nothing about equilibria that are unstable under the iteration.
\par\endgroup

% ===== module dn: dynamic game, one insider, uniqueness outside the affine class =====
\begingroup
\providecommand{\E}{}\renewcommand{\E}{\mathbb{E}}
\providecommand{\Var}{}\renewcommand{\Var}{\operatorname{Var}}
\providecommand{\Cov}{}\renewcommand{\Cov}{\operatorname{Cov}}

\section{The dynamic game with one insider: uniqueness outside the affine class}\label{dn:sec:overview}

Section~\ref{nu:sec:dynamic} proves uniqueness of the linear equilibrium of the dynamic game in two narrow classes beyond the affine Markov class of Theorem~\ref{thm:law3-affine}: profiles whose pricing error is independent of the public history (Proposition~\ref{nu:thm:levy-cramer}), and, in continuous time, smooth Markov pricing rules with a two-sided exponential bound on the impact and an assumed transversality condition (Proposition~\ref{nu:thm:ct-unique}). Both classes presuppose, in one form or another, the Gaussian posterior with deterministic variance that one would like to derive. Sections~\ref{dn:sec:ct} to~\ref{dn:sec:numerics} treat the case of one insider without that presupposition. The results are the following.
\begin{enumerate}
\item \emph{Continuous time, reduction} (Proposition~\ref{dn:prop:reduction}, Remark~\ref{dn:rem:back}). The necessary conditions of the insider's problem turn every smooth pricing rule \(dp = \mu\,dt + \lambda(t, p)\,dY\) that is Markov in the price and supports a classical value function into a function \(p_t = h(\tau(t), \Xi_t)\) of the weighted order flow \(\Xi_t = \int_0^t e^{-\nu s}\,dY_s\), where \(h\) solves the backward heat equation on the strip \((0, \sigma^2/2\nu) \times \mathbb{R}\). In the clock \(\tau\) the payoff and the information structure of the game with an exponential deadline are those of the fixed-horizon game of \citet{back1992} with horizon \(\sigma^2/2\nu\).
\item \emph{Continuous time, uniqueness} (Theorem~\ref{dn:thm:unique}, Lemma~\ref{dn:lem:linear}). In the class of Definition~\ref{dn:def:class} the only equilibrium pricing rule is the linear one, \(\lambda = \sigma^{-1}\sqrt{2\nu\Sigma_0}\,e^{-\nu t}\), and this rule belongs to the class. The class imposes no bound on \(\lambda\) and no condition at \(t = \infty\): transversality is derived from optimality (Lemma~\ref{dn:lem:transv}).
\item \emph{Continuous time, general value} (Corollary~\ref{dn:cor:general}). For a value with any law of finite variance the same argument identifies the only possible pricing rule of the class: the heat extension of the monotone transport of \(\mathcal{N}(0, \sigma^2/2\nu)\) onto the law of the value. This is the pricing rule of the equilibrium of Theorem~\ref{ng:thm:ct}; for a Bernoulli value it is the time-homogeneous rule of \citet{backbaruch2004}.
\item \emph{Discrete time} (Section~\ref{dn:sec:dt}). A rational pricing rule that is Markov in the price forces the posterior to be a function of the price whenever the order is affine in the value (Lemma~\ref{dn:lem:tweedie}). A scalar public state forces a one-parameter exponential family at every date (Proposition~\ref{dn:prop:expfam}). Three uniqueness statements follow, each for regular equilibria (Assumption~\ref{dn:ass:reg}) and each ending in Theorem~\ref{thm:law3-affine}: for orders that are affine in the value with arbitrary dependence of slope and intercept on the price (Theorem~\ref{dn:thm:condaffine}), for orders that are a function of the gap when the state is scalar (Corollary~\ref{dn:cor:gap}), and for orders that are affine in a nonlinear coordinate \(\psi(v)\) and in the public statistic (Theorem~\ref{dn:thm:psiaffine}).
\item \emph{What is missing} (Section~\ref{dn:sec:obstruction}). Two questions separate these statements from uniqueness among all rational Markov pricing rules in discrete time: whether a regression function identifies the prior when the order is nonlinear in the value, and whether the first-order system \eqref{dn:eq:E1} has solutions in which both \(\psi\) and the public component are nonlinear.
\end{enumerate}
Nothing in these sections covers pricing rules that depend on the path of the order flow beyond a scalar state, value functions that are not classical solutions, mixed strategies, or more than one insider. For \(n \ge 2\) the dynamic game remains as in Section~\ref{nu:sec:dynamic}: uniqueness is known in the affine Markov class and in the class of Proposition~\ref{nu:thm:levy-cramer} only. Section~\ref{dn:sec:numerics} reports numerical checks of the identities used; none of them enters a proof.

\section{Continuous time: reduction to the fixed-horizon game and uniqueness among smooth Markov rules}\label{dn:sec:ct}

\subsection{Setting and the class}

Let \((\mathcal{G}_t)_{t \ge 0}\) be a filtration satisfying the usual conditions. The value \(v\) is \(\mathcal{G}_0\)-measurable with law \(\mathcal{N}(0, \Sigma_0)\), \(\Sigma_0 > 0\), and \(B\) is a \((\mathcal{G}_t)\)-Brownian motion, so that \(B\) is independent of \(v\). The order flow is \(dY_t = \theta_t\,dt + \sigma\,dB_t\) with \(\sigma > 0\), where the insider's rate \(\theta\) is \((\mathcal{G}_t)\)-progressively measurable. The announcement time \(L\) is exponential with rate \(\nu > 0\) and independent of \(\mathcal{G}_\infty\). Trading stops at \(L\), so the expected profit of the insider given \(v\) is \(\E[\int_0^\infty e^{-\nu t}(v - p_t)\theta_t\,dt \mid v]\). Write \(\mathcal{F}^Y\) for the filtration generated by \(Y\), and
\begin{equation}\label{dn:eq:clock}
 \Xi_t := \int_0^t e^{-\nu s}\,dY_s, \qquad \tau(t) := \frac{\sigma^2}{2\nu}\bigl(1 - e^{-2\nu t}\bigr), \qquad \tau_\infty := \frac{\sigma^2}{2\nu}, \qquad \kappa := \frac{\sqrt{2\nu\Sigma_0}}{\sigma} = \sqrt{\frac{\Sigma_0}{\tau_\infty}} .
\end{equation}

\begin{definition}[smooth Markov equilibrium]\label{dn:def:class}
A pair \((\theta, p)\) is a \emph{smooth Markov equilibrium} if the following hold.
\begin{enumerate}
\item[(M1)] \emph{Pricing rule.} \(dp_t = \mu(t, p_t)\,dt + \lambda(t, p_t)\,dY_t\), \(p_0 = 0\), with \(\mu \in C^{0, 1}\) and \(\lambda \in C^{1, 2}\) on \([0, \infty) \times \mathbb{R}\) and \(\lambda \ne 0\) everywhere. For the equilibrium order flow the equation has a solution for all \(t \ge 0\), and \(p_t = \E[v \mid \mathcal{F}^Y_t]\).
\item[(M2)] \emph{Admissibility and optimality.} A strategy \(\theta\) is admissible if the price equation has a solution for all \(t \ge 0\), \(\E\int_0^t \theta_s^2\,ds < \infty\) for all \(t\), and \(\E\int_0^\infty e^{-\nu t}|(v - p_t)\theta_t|\,dt < \infty\). The equilibrium strategy is admissible, and for almost every \(v\) its expected profit given \(v\) equals \(J(0, 0; v)\), with \(J\) as in (M3).
\item[(M3)] \emph{Value function.} For every \(v \in \mathbb{R}\) the value function \(J(t, p; v)\), the supremum over admissible strategies of the expected remaining profit of an insider with value \(v\), given survival to \(t\) and \(p_t = p\), is finite; \(J\) is Borel measurable in \((t, p, v)\); for each \(v\) it is of class \(C^{1, 3}\) in \((t, p)\) with continuous \(\partial_t\partial_p J\), and it satisfies the Hamilton-Jacobi-Bellman equation
\[
 J_t + \mu J_p + \sup_{\theta \in \mathbb{R}}\bigl\{(v - p + \lambda J_p)\theta\bigr\} + \tfrac{1}{2}\sigma^2\lambda^2 J_{pp} - \nu J = 0 \qquad \text{on } [0, \infty) \times \mathbb{R} .
\]
\end{enumerate}
\end{definition}

No bound on \(\lambda\), no growth condition and no condition at \(t = \infty\) is imposed. Hypothesis (M3) is the restrictive one: it excludes equilibria whose value function is not a classical solution, and it is a hypothesis on an equilibrium object, not on primitives. The integrability of gains in (M2) makes the expected profit well defined. The filtration \((\mathcal{G}_t)\) may be larger than the one generated by \((v, B)\); a randomization of the insider at time zero is therefore allowed.

\subsection{Necessary conditions and the reduction to a heat equation}

\begin{lemma}[necessary conditions]\label{dn:lem:nec}
In a smooth Markov equilibrium, \(\mu \equiv 0\),
\begin{equation}\label{dn:eq:hjb}
 J_p(t, p; v) = -\frac{v - p}{\lambda(t, p)}, \qquad J_t + \tfrac{1}{2}\sigma^2\lambda^2 J_{pp} - \nu J = 0,
\end{equation}
and
\begin{equation}\label{dn:eq:pde}
 \lambda_t + \tfrac{1}{2}\sigma^2\lambda^2\lambda_{pp} + \nu\lambda = 0 \qquad \text{on } [0, \infty) \times \mathbb{R} .
\end{equation}
Moreover, on the equilibrium path \(Y/\sigma\) is an \(\mathcal{F}^Y\)-Brownian motion.
\end{lemma}

\begin{proof}
The supremum in (M3) is finite only if \(v - p + \lambda J_p = 0\). Then \(\lambda^2 J_{pp} = \lambda + (v - p)\lambda_p\). The remaining equation expresses \(J_t\) through functions that are \(C^1\) in \(p\); differentiating it in \(p\), using \(\partial_p J_t = \partial_t J_p\) and inserting \(J_p\) gives, for all \((t, p, v)\),
\[
 \frac{\mu}{\lambda} + (v - p)\Bigl[\frac{\lambda_t}{\lambda^2} - \partial_p\Bigl(\frac{\mu}{\lambda}\Bigr) + \tfrac{1}{2}\sigma^2\lambda_{pp} + \frac{\nu}{\lambda}\Bigr] = 0 .
\]
The left side is affine in \(v\) with coefficients that do not depend on \(v\), so both coefficients vanish: \(\mu \equiv 0\) and \eqref{dn:eq:pde}. This is the computation of \citet{back1992} and of \citet[Section~3]{cetin2018}. Let \(dY_t = \hat{\theta}_t\,dt + \sigma\,d\hat{B}_t\) be the innovation representation, \(\hat{\theta}_t = \E[\theta_t \mid \mathcal{F}^Y_t]\), with \(\hat{B}\) an \(\mathcal{F}^Y\)-Brownian motion. Then \(dp_t = \lambda\hat{\theta}_t\,dt + \sigma\lambda\,d\hat{B}_t\). Since \(p\) is an \(\mathcal{F}^Y\)-martingale, the continuous process \(\int_0^t \lambda(s, p_s)\hat{\theta}_s\,ds\) is a local martingale of finite variation, hence zero, and \(\hat{\theta} = 0\) because \(\lambda \ne 0\).
\end{proof}

\begin{proposition}[reduction]\label{dn:prop:reduction}
In a smooth Markov equilibrium there is a function \(h \in C^{1, 2}((0, \tau_\infty) \times \mathbb{R})\) with
\begin{equation}\label{dn:eq:heat}
 h_\tau + \tfrac{1}{2} h_{zz} = 0, \qquad h_z > 0, \qquad h(\tau, \cdot) \ \text{a bijection of } \mathbb{R},
\end{equation}
such that, for every progressively measurable \(\theta\) with \(\int_0^t |\theta_s|\,ds < \infty\) for all \(t\), the price equation has a unique solution for all \(t \ge 0\) and, for all \(t > 0\),
\begin{equation}\label{dn:eq:rep}
 p_t = h\bigl(\tau(t), \Xi_t\bigr), \qquad \lambda(t, p) = e^{-\nu t}\,h_z\bigl(\tau(t), h(\tau(t), \cdot)^{-1}(p)\bigr).
\end{equation}
In particular \(\lambda > 0\). For every \(v\), the function \(\mathcal{J}(\tau(t), z; v) := e^{-\nu t} J\bigl(t, h(\tau(t), z); v\bigr)\) satisfies
\begin{equation}\label{dn:eq:calJ}
 \mathcal{J} \ge 0, \qquad \mathcal{J}_z(\tau, z; v) = -\bigl(v - h(\tau, z)\bigr), \qquad \mathcal{J}_\tau + \tfrac{1}{2}\mathcal{J}_{zz} = 0 .
\end{equation}
\end{proposition}

\begin{proof}
Put \(\tilde{\lambda} := e^{\nu t}\lambda\), so that \eqref{dn:eq:pde} reads \(\tilde{\lambda}_t + \frac{1}{2}\sigma^2 e^{-2\nu t}\tilde{\lambda}^2\tilde{\lambda}_{pp} = 0\), and \(G(t, p) := \int_0^p \tilde{\lambda}(t, x)^{-1}\,dx\). Then \(G_p = 1/\tilde{\lambda}\), \(G_{pp} = -\tilde{\lambda}_p/\tilde{\lambda}^2\) and
\[
 G_t(t, p) = -\int_0^p \frac{\tilde{\lambda}_t}{\tilde{\lambda}^2}\,dx = \tfrac{1}{2}\sigma^2 e^{-2\nu t}\bigl(\tilde{\lambda}_p(t, p) - \tilde{\lambda}_p(t, 0)\bigr).
\]
For \(\theta\) as in the statement the price equation, whose coefficient is locally Lipschitz in \(p\), has a unique solution up to an explosion time. Before that time \(d\langle p \rangle_t = \sigma^2\lambda^2\,dt\), and It\^o's formula gives, pathwise,
\[
 dG(t, p_t) = -\tfrac{1}{2}\sigma^2 e^{-2\nu t}\tilde{\lambda}_p(t, 0)\,dt + e^{-\nu t}\,dY_t ,
\]
because the terms with \(\tilde{\lambda}_p(t, p_t)\) cancel. Hence \(G(t, p_t) = \Xi_t - c(t)\), where
\[
 c(t) := \tfrac{1}{2}\sigma^2\int_0^t e^{-2\nu s}\tilde{\lambda}_p(s, 0)\,ds .
\] The range of \(G(t, \cdot)\) is an open interval. By Lemma~\ref{dn:lem:nec}, on the equilibrium path \(\Xi_t = \sigma\int_0^t e^{-\nu s}\,d\hat{B}_s\) has the law \(\mathcal{N}(0, \tau(t))\), whose support is \(\mathbb{R}\) for \(t > 0\); since \(\Xi_t - c(t)\) lies in the range of \(G(t, \cdot)\) almost surely, the range is \(\mathbb{R}\). Let \(H(t, \cdot)\) be the inverse of \(p \mapsto G(t, p) + c(t)\), a bijection of \(\mathbb{R}\) for \(t > 0\). Then \(p_t = H(t, \Xi_t)\) before the explosion time, which is therefore infinite. Further \(H_z = \tilde{\lambda}\), \(H_{zz} = \tilde{\lambda}\tilde{\lambda}_p\), and differentiating \(H(t, G(t, p) + c(t)) = p\) in \(t\) gives \(H_t = -\tilde{\lambda}\,(G_t + c') = -\frac{1}{2}\sigma^2 e^{-2\nu t}\tilde{\lambda}\tilde{\lambda}_p = -\frac{1}{2}\sigma^2 e^{-2\nu t} H_{zz}\), all functions of \(p\) being evaluated at \(p = H(t, z)\). Since \(\tau'(t) = \sigma^2 e^{-2\nu t}\), the function \(h(\tau(t), z) := H(t, z)\) satisfies the heat equation in \eqref{dn:eq:heat}, \(h_z \ne 0\), and \eqref{dn:eq:rep}.

For \eqref{dn:eq:calJ}: \(J \ge 0\) because not trading is admissible. Fix \(v\) and put \(k(t, z) := e^{-\nu t} J(t, H(t, z); v)\). By \eqref{dn:eq:hjb} and \(H_z = e^{\nu t}\lambda\), \(k_z = e^{-\nu t} J_p H_z = -(v - H)\). Further \(k_t = e^{-\nu t}[J_t - \nu J + J_p H_t]\) and \(k_{zz} = e^{-\nu t}[J_{pp} H_z^2 + J_p H_{zz}]\), so with \(H_t = -\frac{1}{2}\sigma^2 e^{-2\nu t} H_{zz}\) and \(e^{-2\nu t} H_z^2 = \lambda^2\),
\[
 k_t + \tfrac{1}{2}\sigma^2 e^{-2\nu t} k_{zz} = e^{-\nu t}\bigl[J_t - \nu J + \tfrac{1}{2}\sigma^2\lambda^2 J_{pp}\bigr] = 0 .
\]
Since \(\mathcal{J}(\tau(t), z; v) = k(t, z)\) and \(\tau'(t) = \sigma^2 e^{-2\nu t}\), this is \(\mathcal{J}_\tau + \frac{1}{2}\mathcal{J}_{zz} = 0\).

The continuous function \(h_z\) has no zero on the connected set \((0, \tau_\infty) \times \mathbb{R}\), so its sign is constant. If \(h_z < 0\), then \(\mathcal{J}_{zz} = h_z < 0\), and \(\mathcal{J}(\tau, \cdot\,; v)\) would be strictly concave and nonnegative on \(\mathbb{R}\), which is impossible. Hence \(h_z > 0\).
\end{proof}

\begin{remark}[the game in the clock \(\tau\)]\label{dn:rem:back}
Let \(\phi_\tau := e^{\nu t}\theta_t/\sigma^2\) at \(\tau = \tau(t)\). Then \(d\Xi = \phi\,d\tau + dW\), where \(W_\tau := \sigma\int_0^{t(\tau)} e^{-\nu s}\,dB_s\) is a Brownian motion in the clock \(\tau\), and \(e^{-\nu t}\theta_t\,dt = \phi_\tau\,d\tau\), so that
\[
 \E\int_0^\infty e^{-\nu t}(v - p_t)\theta_t\,dt = \E\int_0^{\tau_\infty} (v - p_\tau)\,\phi_\tau\,d\tau .
\]
The map \(Y \mapsto \Xi\) is a bijection of paths that preserves filtrations. For absolutely continuous strategies and for all pricing rules, Markov or not, the game with an exponential deadline and noise volatility \(\sigma\) therefore has the payoff functional and the information structure of the game of \citet{back1992} with unit noise volatility on the half-open horizon \([0, \tau_\infty)\): discounting at the hazard rate and a finite horizon coincide once time is measured by the cumulated discounted noise variance. The admissibility conditions of (M2) are transported by the same change of variables; they are not literally those of \citet{back1992}, whose strategies are semimartingales and whose class of pricing rules \(p_t = H(t, Y_t)\) carries its own growth conditions, so the uniqueness statement of that paper within its class is not quoted here in place of a proof. Proposition~\ref{dn:prop:reduction} adds that a rule which is Markov in \((t, p)\) and supports a classical value function is of Back's form, a caloric function of the cumulated signal. By the representation theorem of \citet{widder1944} for nonnegative solutions of the heat equation, applied to \(h_z\) in the variable \(\tau_\infty - \tau\), such rules are parametrized by nonnegative measures on \(\mathbb{R}\), the derivative of the terminal profile \(h(\tau_\infty, \cdot)\). The proof of Theorem~\ref{dn:thm:unique} does not use this representation.
\end{remark}

\subsection{Transversality is a consequence of optimality}

\begin{lemma}[derived transversality]\label{dn:lem:transv}
In a smooth Markov equilibrium, along the equilibrium path,
\[
 \lim_{t \to \infty}\E\bigl[e^{-\nu t} J(t, p_t; v)\bigr] = 0 .
\]
\end{lemma}

\begin{proof}
By It\^o's formula with the \(\mathcal{G}_0\)-measurable parameter \(v\), \eqref{dn:eq:hjb} and \(\mu \equiv 0\), under the equilibrium strategy,
\[
 e^{-\nu t} J(t, p_t; v) = J(0, 0; v) - \int_0^t e^{-\nu s}(v - p_s)\theta_s\,ds - \sigma\int_0^t e^{-\nu s}(v - p_s)\,dB_s .
\]
Since \(p_s = \E[v \mid \mathcal{F}^Y_s]\), \(\E(v - p_s)^2 \le \Sigma_0\), so the stochastic integral is a square integrable \((\mathcal{G}_t)\)-martingale that vanishes at zero. By (M2), \(J(0, 0; v)\) equals the equilibrium expected profit given \(v\) for almost every \(v\), and \(\E J(0, 0; v) = \E\int_0^\infty e^{-\nu s}(v - p_s)\theta_s\,ds\) is finite. Taking expectations,
\[
 \E\bigl[e^{-\nu t} J(t, p_t; v)\bigr] = \E\int_t^\infty e^{-\nu s}(v - p_s)\theta_s\,ds \longrightarrow 0
\]
by dominated convergence and the integrability in (M2).
\end{proof}

\subsection{Uniqueness}

\begin{theorem}[uniqueness among smooth Markov pricing rules]\label{dn:thm:unique}
In every smooth Markov equilibrium,
\[
 \mu \equiv 0, \qquad \lambda(t, p) = \frac{\sqrt{2\nu\Sigma_0}}{\sigma}\,e^{-\nu t} \quad \text{for all } (t, p), \qquad p_t = \kappa\,\Xi_t .
\]
\end{theorem}

\begin{proof}
Let \(h\) and \(\mathcal{J}\) be as in Proposition~\ref{dn:prop:reduction}.

\emph{Step 1: limits.} On the equilibrium path \(\Xi\) is an \(\mathcal{F}^Y\)-martingale with \(\E\,\Xi_t^2 = \tau(t) \le \tau_\infty\) (Lemma~\ref{dn:lem:nec}). Hence \(\Xi_t \to \Xi_\infty\) almost surely and in \(L^2\), and \(\Xi_\infty \sim \mathcal{N}(0, \tau_\infty)\). By Lemma~\ref{dn:lem:transv} and \(\mathcal{J} \ge 0\), the variables \(\mathcal{J}(\tau(t), \Xi_t; v) = e^{-\nu t} J(t, p_t; v)\) tend to zero in \(L^1\), so there are \(t_m \to \infty\) with \(\mathcal{J}(\tau_m, \Xi_{t_m}; v) \to 0\) almost surely, \(\tau_m := \tau(t_m)\). The functions \(h(\tau_m, \cdot)\) are increasing. By Helly's selection theorem, applied to \(\arctan h(\tau_m, \cdot)\), we may pass to a subsequence along which \(h(\tau_m, x) \to h_\infty(x)\) for every \(x \in \mathbb{R}\), where \(h_\infty : \mathbb{R} \to [-\infty, \infty]\) is nondecreasing.

\emph{Step 2: the value is the terminal profile of the signal.} By \eqref{dn:eq:calJ}, for all \(z, c \in \mathbb{R}\),
\begin{equation}\label{dn:eq:lower}
 \mathcal{J}(\tau, z; v) = \mathcal{J}(\tau, c; v) + \int_z^c \bigl(v - h(\tau, y)\bigr)\,dy \;\ge\; \int_z^c \bigl(v - h(\tau, y)\bigr)\,dy .
\end{equation}
Fix a rational \(\varepsilon > 0\) and consider the event \(\{v > h_\infty(\Xi_\infty + \varepsilon)\}\). On it choose a real \(M\) with \(h_\infty(\Xi_\infty + \varepsilon) < M < v\). For large \(m\), \(h(\tau_m, \Xi_\infty + \varepsilon) < M\), so \(h(\tau_m, y) < M\) for all \(y \le \Xi_\infty + \varepsilon\) by monotonicity, and \eqref{dn:eq:lower} with \(z = \Xi_{t_m}\), \(c = \Xi_\infty + \varepsilon\) gives
\[
 \mathcal{J}(\tau_m, \Xi_{t_m}; v) \ge (v - M)\bigl(\Xi_\infty + \varepsilon - \Xi_{t_m}\bigr) \longrightarrow (v - M)\,\varepsilon > 0 ,
\]
which contradicts Step~1 unless the event has probability zero. The same argument with \(c = \Xi_\infty - \varepsilon\) excludes \(\{v < h_\infty(\Xi_\infty - \varepsilon)\}\). Therefore, almost surely, \(h_\infty(\Xi_\infty - \varepsilon) \le v \le h_\infty(\Xi_\infty + \varepsilon)\) for all rational \(\varepsilon > 0\). A nondecreasing function with values in \([-\infty, \infty]\) has at most countably many discontinuities, and the law of \(\Xi_\infty\) has no atoms, so
\begin{equation}\label{dn:eq:terminal}
 v = h_\infty(\Xi_\infty) \qquad \text{almost surely.}
\end{equation}

\emph{Step 3: monotone transport.} By \eqref{dn:eq:terminal} the nondecreasing map \(h_\infty\) carries \(\mathcal{N}(0, \tau_\infty)\) to \(\mathcal{N}(0, \Sigma_0)\). The nondecreasing map between two laws on the line, the first without atoms, is unique almost everywhere, so \(h_\infty(x) = \kappa x\) for almost every \(x\) and \(v = \kappa\,\Xi_\infty\). Since \(\Xi\) is an \(L^2\)-bounded \(\mathcal{F}^Y\)-martingale, \(p_t = \E[v \mid \mathcal{F}^Y_t] = \kappa\,\Xi_t\).

\emph{Step 4: the rule.} Comparing quadratic variations in \(dp_t = \kappa e^{-\nu t}\,dY_t\) and \(dp_t = \lambda(t, p_t)\,dY_t\) gives \(\lambda(t, p_t)^2 = \kappa^2 e^{-2\nu t}\) for almost every \(t\), almost surely. For \(t > 0\) the law of \(p_t = \kappa\,\Xi_t\) has full support, and \(\lambda\) is continuous and positive, so \(\lambda(t, p) = \kappa e^{-\nu t}\) for all \((t, p)\).
\end{proof}

\begin{lemma}[the linear rule belongs to the class]\label{dn:lem:linear}
Let \(\lambda_t := \kappa e^{-\nu t}\), \(\mu \equiv 0\), \(p_t = \kappa\,\Xi_t\), and \(\theta_t = \beta_t(v - p_t)\) with \(\beta_t := (2\nu/\kappa)\,e^{\nu t}\). Then \((\theta, p)\) is a smooth Markov equilibrium, with value function
\[
 J(t, p; v) = \frac{(v - p)^2}{2\lambda_t} + \frac{\sigma^2\lambda_t}{4\nu}, \qquad \E\,J(0, 0; v) = \sigma\sqrt{\frac{\Sigma_0}{2\nu}} = G_{\max} .
\]
\end{lemma}

\begin{proof}
\emph{Rationality.} The observation \(dY_t = \beta_t(v - p_t)\,dt + \sigma\,dB_t\) is linear in \(v\), and \(p_t\) is a functional of the observed path. By the Kalman-Bucy filter the conditional law of \(v\) given \(\mathcal{F}^Y_t\) is \(\mathcal{N}(m_t, \Sigma_t)\) with \(\Sigma_t' = -\beta_t^2\Sigma_t^2/\sigma^2\) and \(dm_t = \sigma^{-2}\beta_t\Sigma_t\,(dY_t - \beta_t(m_t - p_t)\,dt)\). The solution of the first equation is \(\Sigma_t = \Sigma_0 e^{-2\nu t}\), because \(\beta_t^2\Sigma_t/\sigma^2 = 4\nu^2\Sigma_0/(\kappa^2\sigma^2) = 2\nu\); then \(\sigma^{-2}\beta_t\Sigma_t = \lambda_t\), and \(m = p\) solves the second equation with \(m_0 = p_0 = 0\). Hence \(p_t = \E[v \mid \mathcal{F}^Y_t]\).

\emph{The function \(J\).} \(J_p = -(v - p)/\lambda_t\), and with \(\lambda_t' = -\nu\lambda_t\),
\[
 J_t + \tfrac{1}{2}\sigma^2\lambda_t^2 J_{pp} - \nu J = \frac{\nu(v - p)^2}{2\lambda_t} - \frac{\sigma^2\lambda_t}{4} + \frac{\sigma^2\lambda_t}{2} - \frac{\nu(v - p)^2}{2\lambda_t} - \frac{\sigma^2\lambda_t}{4} = 0 .
\]
So \(J\) is smooth, nonnegative and satisfies the equation of (M3). Fix \(v\), a state \((t, p)\) and a strategy that is admissible from that state. By It\^o's formula, for \(T \ge t\),
\[
 e^{-\nu T} J(T, p_T; v) + \int_t^T e^{-\nu s}(v - p_s)\theta_s\,ds = e^{-\nu t} J(t, p; v) - \sigma\int_t^T e^{-\nu s}(v - p_s)\,dB_s .
\]
Stopping the local martingale on the right at a localizing sequence, taking expectations, using \(J \ge 0\) and letting the sequence and then \(T\) tend to infinity with the integrability of gains gives \(\E\int_t^\infty e^{-\nu s}(v - p_s)\theta_s\,ds \le e^{-\nu t} J(t, p; v)\).

\emph{Attainment.} Under \(\theta_s = \beta_s(v - p_s)\) the gap \(w_s := v - p_s\) solves \(dw_s = -2\nu w_s\,ds - \sigma\kappa e^{-\nu s}\,dB_s\), since \(\lambda_s\beta_s = 2\nu\). From the state \((t, p)\),
\[
 \E\,w_s^2 = (v - p)^2 e^{-4\nu(s - t)} + \sigma^2\kappa^2\int_t^s e^{-4\nu(s - x)} e^{-2\nu x}\,dx \le (v - p)^2 e^{-4\nu(s - t)} + \frac{\sigma^2\kappa^2}{2\nu}\,e^{-2\nu s} .
\]
Hence the stochastic integral above is a martingale, \(e^{-\nu s}\beta_s\,\E\,w_s^2 = (2\nu/\kappa)\,\E\,w_s^2\) is integrable on \([t, \infty)\), \(\E\int_t^T \theta_s^2\,ds < \infty\), and \(\E[e^{-\nu T} J(T, p_T; v)] = \E\,w_T^2/2\kappa + \sigma^2\kappa e^{-2\nu T}/4\nu \to 0\). The strategy is admissible from every state and attains \(e^{-\nu t} J(t, p; v)\), so \(J\) is the value function and (M2) and (M3) hold. Finally \(\E\,J(0, 0; v) = \Sigma_0/2\kappa + \sigma^2\kappa/4\nu\), and each term equals \(\frac{1}{2}\sigma\sqrt{\Sigma_0/2\nu}\).
\end{proof}

\begin{remark}[comparison with Proposition~\ref{nu:thm:ct-unique}]\label{dn:rem:compare}
Proposition~\ref{nu:thm:ct-unique} assumes \(\underline{\lambda}\,e^{-\nu t} \le \lambda \le \overline{\lambda}\,e^{-\nu t}\) and the limit of Lemma~\ref{dn:lem:transv}. The bound was used twice: to make \(G(t, \cdot)\) onto, which here follows from the support of \(\Xi_t\), and to turn the value function into the quadratic bound \((v - p)^2/2\overline{\lambda}\) and the family \(H(t, \cdot)\) into a uniformly Lipschitz one. Step~2 replaces both by monotonicity of \(h(\tau, \cdot)\) and the one-sided estimate \eqref{dn:eq:lower}, which needs no modulus of continuity. The sign \(\lambda > 0\) is derived, and the smoothness required of \(\mu\) and \(\lambda\) is lower. In exchange, (M2) asks that the gains of the equilibrium strategy be absolutely integrable, a condition under which the expected profit is well defined and which Proposition~\ref{nu:thm:ct-unique} leaves implicit, and (M3) asks for measurability in \(v\). Apart from these two conditions, and the definition of admissible strategies that goes with the first, the hypotheses of Theorem~\ref{dn:thm:unique} are weaker than those of that proposition; since the two sets of hypotheses are not literally nested, the proposition is kept. The class of Theorem~\ref{dn:thm:unique} admits candidate rules with \(e^{\nu t}\lambda\) unbounded in the price, for example those generated through \eqref{dn:eq:rep} by \(h = \kappa[z + \varepsilon(z^3 + 3(\tau_\infty - \tau)z)]\) or \(h = z + \varepsilon e^{(\tau_\infty - \tau)/2}\sinh z\) with \(\varepsilon > 0\); these satisfy \eqref{dn:eq:pde}, and the first admits a function \(\mathcal{J}\) with the properties \eqref{dn:eq:calJ} (Section~\ref{dn:sec:numerics}), so that they are excluded only by Steps~2 and~3.
\end{remark}

\subsection{A value with an arbitrary law of finite variance}

\begin{corollary}[a value with an arbitrary law]\label{dn:cor:general}
Let \(v\) have a law \(F\) with finite variance and at least two points in its support, let \(q_F\) be its quantile function, and let \(I\) be the interior of the convex hull of the support of \(F\). In Definition~\ref{dn:def:class} replace \(\mathbb{R}\) by \(I\) as the domain of the price, with \(p_0 = \E\,v \in I\), and require (M3) for \(v\) in the support of \(F\). In every smooth Markov equilibrium, for all \(t > 0\),
\begin{equation}\label{dn:eq:hF}
 p_t = h_F\bigl(\tau(t), \Xi_t\bigr), \qquad h_F(\tau, z) := \E\Bigl[q_F\Bigl(\Phi\Bigl(\frac{z + \sqrt{\tau_\infty - \tau}\,N}{\sqrt{\tau_\infty}}\Bigr)\Bigr)\Bigr], \quad N \sim \mathcal{N}(0, 1),
\end{equation}
and \(\lambda(t, p) = e^{-\nu t}\,\partial_z h_F(\tau(t), z)\) at \(z = h_F(\tau(t), \cdot)^{-1}(p)\), \(p \in I\). In particular the pricing rule of a smooth Markov equilibrium is unique if such an equilibrium exists. If \(F\) is Bernoulli on \(\{0, 1\}\), then
\[
 \lambda(t, p) = \frac{\sqrt{2\nu}}{\sigma}\,\varphi\bigl(\Phi^{-1}(p)\bigr), \qquad 0 < p < 1,
\]
which does not depend on \(t\) and solves \(\lambda\lambda'' = -2\nu/\sigma^2\).
\end{corollary}

\begin{proof}
In Lemma~\ref{dn:lem:nec} the displayed identity holds for all \((t, p) \in [0, \infty) \times I\) and all \(v\) in the support; two distinct values of \(v\) give that both coefficients vanish. In Proposition~\ref{dn:prop:reduction} take \(G(t, p) = \int_{p_0}^p \tilde{\lambda}(t, x)^{-1}\,dx\); its range is \(\mathbb{R}\) for \(t > 0\) as before, \(H(t, \cdot)\) is a bijection from \(\mathbb{R}\) onto \(I\), and \eqref{dn:eq:calJ} and \(h_z > 0\) hold for \(v\) in the support. Lemma~\ref{dn:lem:transv} uses only \(\E\,v^2 < \infty\). Steps~1 and~2 of the proof of Theorem~\ref{dn:thm:unique} do not use the law of \(v\): the point \(c\) in \eqref{dn:eq:lower} is arbitrary, and \(v\) may lie on the boundary of \(I\). They give \(v = h_\infty(\Xi_\infty)\) almost surely, with \(h_\infty\) nondecreasing and \(\Xi_\infty \sim \mathcal{N}(0, \tau_\infty)\). By uniqueness of the nondecreasing transport, \(h_\infty = q_F \circ \Phi(\cdot/\sqrt{\tau_\infty})\) almost everywhere. Since \(\Xi_\infty - \Xi_t\) is independent of \(\mathcal{F}^Y_t\) with law \(\mathcal{N}(0, \tau_\infty - \tau(t))\), \(p_t = \E[h_\infty(\Xi_\infty) \mid \mathcal{F}^Y_t] = h_F(\tau(t), \Xi_t)\). Both \(H(t, \cdot)\) and \(h_F(\tau(t), \cdot)\) are continuous and the law of \(\Xi_t\) has full support, so \(H(t, \cdot) = h_F(\tau(t), \cdot)\) for \(t > 0\); in particular the range of \(h_F(\tau(t), \cdot)\) is \(I\), and \eqref{dn:eq:rep} gives \(\lambda\). For the Bernoulli law with \(\Pr(v = 1) = \pi\), \(h_F(\tau, z) = \Phi((z - c_0)/\sqrt{\tau_\infty - \tau})\) with \(c_0 = \sqrt{\tau_\infty}\,\Phi^{-1}(1 - \pi)\), so \(\partial_z h_F = \varphi(\Phi^{-1}(p))/\sqrt{\tau_\infty - \tau}\) at \(p = h_F(\tau, z)\), and \(\sqrt{\tau_\infty - \tau(t)} = \sigma e^{-\nu t}/\sqrt{2\nu}\). With \(g := \varphi \circ \Phi^{-1}\) one has \(g' = -\Phi^{-1}\) and \(g'' = -1/g\).
\end{proof}

\begin{remark}[existence, and relation to Theorem~\ref{ng:thm:ct}]\label{dn:rem:exist}
In the notation of Theorem~\ref{ng:thm:ct}, \(h = q_F \circ \Phi\), \(\hat{\xi}_t = \Xi_t/\sqrt{\tau_\infty}\) and \(S_t = (\tau_\infty - \tau(t))/\tau_\infty\), so the pricing rule \(H(t, \hat{\xi}_t)\) of that theorem is \(h_F(\tau(t), \Xi_t)\). Corollary~\ref{dn:cor:general} therefore states that the pricing rule of the equilibrium of Theorem~\ref{ng:thm:ct} is the only one a smooth Markov equilibrium can have. Whether that equilibrium is itself a smooth Markov equilibrium in the sense of the corollary is settled here for the Gaussian law only (Lemma~\ref{dn:lem:linear}). For a general law, the function \eqref{ng:eq:J}, written in the price coordinate, has the regularity of (M3) and satisfies the equation of (M3), and Theorem~\ref{ng:thm:ct} shows that it bounds the profit of every admissible strategy from the initial state and that the bound is attained there for almost every \(v\); that it is attained from every state \((t, p)\), which (M3) requires, is not verified. The corollary is a uniqueness statement and does not depend on this.
\end{remark}

\begin{remark}[relation to the literature]\label{dn:rem:lit}
The necessary conditions \eqref{dn:eq:hjb} and \eqref{dn:eq:pde}, the heat equation for the pricing rule and the terminal transport of a Gaussian signal onto the law of the value are those of \citet{back1992}, who proves existence and uniqueness of the equilibrium pricing rule within a class of rules \(p_t = H(t, Y_t)\) on a fixed horizon. The random-deadline model is that of \citet{caldenteystacchetti2010}; the rule of Theorem~\ref{dn:thm:unique} is the limit \(\Delta \downarrow 0\) of the linear equilibrium of Theorem~U. \citet{cetin2018} constructs equilibria for the exponential horizon and general laws of the value in a class of rules driven by a weighted signal of the order flow, and shows that a time-homogeneous equilibrium requires a Bernoulli value; uniqueness is not addressed there (see also \citealp{cetindanilova2018}). Corollary~\ref{dn:cor:general} is consistent with this: \(h_F\) is time homogeneous in the price for the Bernoulli law, where it is the rule of \citet{backbaruch2004}. The representation of nonnegative caloric functions used in Remark~\ref{dn:rem:back} is due to \citet{widder1944}. Relative to these sources, the elements of this section that we have not found there are the identification of the two games in Remark~\ref{dn:rem:back}, the reduction of every rule that is Markov in \((t, p)\) to Back's form without a bound on the impact, the derivation of the terminal condition from optimality (Lemma~\ref{dn:lem:transv} and Step~2), and the resulting statement of Theorem~\ref{dn:thm:unique}. The method is close to that of \citet{back1992}; a targeted literature search found no earlier statement of these elements, which are claimed only to our knowledge.
\end{remark}

\section{Discrete time: three classes in which the equilibrium is linear}\label{dn:sec:dt}

\subsection{Setting}

Auctions take place at \(t = 1, 2, \dots\); auction \(t\) is reached with probability \(q^t\), \(q \in (0, 1)\). One insider knows \(v \sim \mathcal{N}(0, 1)\) and submits \(x_t\) before the noise \(u_t \sim \mathcal{N}(0, 1)\) is drawn; the \(u_t\) are independent of each other and of \(v\). The market maker sees \(y_t = x_t + u_t\) and sets \(p_t = \E[v \mid y_1, \dots, y_t]\), \(p_0 = 0\). This is the model of Chapter~\ref{sec:strategic} with \(n = 1\) in units \(\Sigma_0 = s^2 = 1\). Write \(y^t := (y_1, \dots, y_t)\) for the public history, \(\gamma\) for the law of \(v\), \(\varphi\) for the standard normal density, and \((T_a f)(z) := \E f(z + a u)\), \(u \sim \mathcal{N}(0, 1)\).

Throughout, a \emph{profile} consists of a rule for a public state \(S_t = \mathcal{S}_t(S_{t - 1}, y_t)\), \(S_0 = 0\), strategies \(x_t = X_t(v, S_{t - 1})\) and prices \(p_t = P_t(S_t)\). Conditional laws given a history are taken in their Bayes versions, which are defined for every history because the noise has a positive density. The profile is an \emph{equilibrium} if prices are conditional expectations at every history and the strategy is optimal for the insider against the rule \((\mathcal{S}_t, P_t)\) among admissible deviations, with admissibility and finite continuation values as in Assumption~A4. The following regularity is assumed where first-order conditions are used.

\begin{assumption}[regular equilibrium]\label{dn:ass:reg}
For every \(t\) and \(v\) the value function \(V_t(v, \cdot)\) at the start of auction \(t\) is finite and continuously differentiable in the public state; the equilibrium order is an interior maximizer of the insider's one-step objective; the first-order condition and the envelope formula hold with derivatives taken under the expectation over \(u_t\); and \(T_a|P_t|\) is finite for every \(a > 0\).
\end{assumption}

The linear equilibrium of Theorem~U satisfies Assumption~\ref{dn:ass:reg}: its value function is quadratic in the gap and its prices are affine.

\subsection{Rational Markov prices and affine orders: the posterior is a function of the price}

\begin{lemma}[Tweedie rigidity]\label{dn:lem:tweedie}
Let \(\pi\) and \(\pi'\) be probability laws on \(\mathbb{R}\) with finite mean, \(b \ne 0\), \(c \in \mathbb{R}\), and suppose that
\[
 \E_\pi[v \mid b v + c + u = y] = \E_{\pi'}[v \mid b v + c + u = y] \qquad \text{for almost every } y \in \mathbb{R},
\]
with \(u \sim \mathcal{N}(0, 1)\) independent of \(v\). Then \(\pi = \pi'\). Consequently, if a rational pricing rule has the form \(p_t = P_t(p_{t - 1}, y_t)\) and the date-\(t\) order is \(x_t = \beta_t(p_{t - 1})\,v + c_t(p_{t - 1})\) with \(\beta_t \ne 0\), then the conditional law of \(v\) given \(y^{t - 1}\) depends on \(y^{t - 1}\) only through \(p_{t - 1}\).
\end{lemma}

\begin{proof}
Let \(f(y) := \int \varphi(y - b v - c)\,\pi(dv)\) be the density of \(y\); it is positive and smooth. Differentiating under the integral, \(f'(y) = \int (b v + c - y)\varphi(y - b v - c)\,\pi(dv)\), so
\[
 \frac{d}{dy}\log f(y) = b\,\E_\pi[v \mid y] + c - y
\]
for the Bayes version of the conditional expectation, which is continuous. This is the formula of Robbins and Tweedie \citep{robbins1956,efron2011}. Two continuous regression functions that agree almost everywhere agree everywhere, so the regression function determines \(f\) up to a factor, hence \(f\). Since \(f\) is the density of the law of \(b v + c\) convolved with \(\mathcal{N}(0, 1)\) and the Gaussian characteristic function has no zeros, \(f\) determines the law of \(b v + c\), hence \(\pi\). For the consequence, two histories with the same \(p_{t - 1}\) have the same \((b, c) = (\beta_t(p_{t - 1}), c_t(p_{t - 1}))\) and, by rationality and the Markov form, the same regression function \(P_t(p_{t - 1}, \cdot)\).
\end{proof}

\subsection{A scalar public state forces an exponential family at every date}

For a profile with \(\mathcal{S}_t \in C^1\) and \(\partial_y\mathcal{S}_t \ne 0\), let \(J_0 := \{0\}\) and \(J_t := \mathcal{S}_t(J_{t - 1} \times \mathbb{R})\), the set of values of \(S_t\); for \(t \ge 1\) it is an open interval.

\begin{proposition}[exponential family]\label{dn:prop:expfam}
Consider a profile in which, for every \(t \ge 1\): \(\mathcal{S}_t \in C^1\) with \(\partial_y\mathcal{S}_t \ne 0\); \(X_t\) and \(\partial_v X_t\) are of class \(C^1\) on \(\mathbb{R} \times J_{t - 1}\), with \(\partial_v X_t \ne 0\); and the conditional law of \(v\) given \(y^t\) depends on \(y^t\) only through \(S_t\). Put \(\psi := X_1(\cdot, 0)\). Then there are constants \(a_1 = 1\), \(a_t \ne 0\), and \(C^1\) functions \(c_t\), \(c_1(0) = 0\), with
\begin{equation}\label{dn:eq:expfam}
 X_t(v, S) = a_t\,\psi(v) + c_t(S) \qquad (t \ge 1),
\end{equation}
the canonical statistic \(\hat{S}_t := \hat{S}_{t - 1} + a_t\bigl(y_t - c_t(S_{t - 1})\bigr)\), \(\hat{S}_0 = 0\), is a \(C^1\) function of \(S_t\) with nonvanishing derivative and range \(\mathbb{R}\), and the posterior is
\begin{equation}\label{dn:eq:post}
 \Pr(v \in dv \mid y^t) = \frac{1}{Z_t(\hat{S}_t)}\exp\Bigl(\hat{S}_t\,\psi(v) - \tfrac{1}{2} K_t\,\psi(v)^2\Bigr)\gamma(dv), \qquad K_t := \sum_{j \le t} a_j^2 .
\end{equation}
\end{proposition}

\begin{proof}
The posterior density with respect to \(\gamma\) at \(y^t\) has logarithm \(\Lambda_t(v; y^t) = \sum_{j \le t}\bigl[y_j X_j(v, S_{j - 1}) - \frac{1}{2} X_j(v, S_{j - 1})^2\bigr] - \log Z\), where \(Z\) does not depend on \(v\). By hypothesis \(\partial_v\Lambda_t\), which does not contain \(Z\), is a function \(L_t(v, S_t)\). We prove by induction on \(t\) that \eqref{dn:eq:expfam} holds up to \(t\) and that
\begin{equation}\label{dn:eq:L}
 L_t(v, S_t) = \psi'(v)\bigl[\hat{S}_t - K_t\,\psi(v)\bigr],
\end{equation}
so that \(\hat{S}_t =: A_t(S_t)\) is a function of \(S_t\). For \(t = 1\), \(S_0 = 0\), \(L_1 = \psi'(v)(y_1 - \psi(v))\) and \(\hat{S}_1 = y_1\). Whenever \eqref{dn:eq:L} holds at \(t\): for fixed \(S_{t - 1}\) the map \(y \mapsto \mathcal{S}_t(S_{t - 1}, y)\) is a \(C^1\) diffeomorphism onto an open interval and \(\hat{S}_t\) is affine and onto \(\mathbb{R}\) in \(y\); hence \(A_t\) is \(C^1\) with \(A_t' \ne 0\) on \(J_t\), and \(A_t(J_t) = \mathbb{R}\).

Let \(t \ge 2\) and assume the claim for \(t - 1\). For \((S, y) \in J_{t - 1} \times \mathbb{R}\),
\[
 L_t\bigl(v, \mathcal{S}_t(S, y)\bigr) = \psi'(v)\bigl[A_{t - 1}(S) - K_{t - 1}\psi(v)\bigr] + \bigl(y - X_t(v, S)\bigr)\partial_v X_t(v, S) =: R(S, y; v).
\]
The function \(R\) is \(C^1\) in \((S, y)\), and \(\mathcal{S}_t(S, \cdot)\) has a local \(C^1\) inverse, so \(L_t(v, \cdot)\) is \(C^1\) on \(J_t\). Therefore \(\partial_S R = \chi\,\partial_y R\) with \(\chi := \partial_S\mathcal{S}_t/\partial_y\mathcal{S}_t\), that is,
\begin{equation}\label{dn:eq:kpd}
 \psi'(v) A_{t - 1}'(S) + y\,\partial_S\partial_v X_t - \partial_S\bigl(X_t\,\partial_v X_t\bigr) = \chi(S, y)\,\partial_v X_t .
\end{equation}
Subtracting \eqref{dn:eq:kpd} at two values of \(y\) shows that \(\partial_S\partial_v X_t/\partial_v X_t\) does not depend on \(v\). Hence \(X_t(v, S) = a(S) E(v) + c(S)\) with \(a > 0\) of class \(C^1\), \(a(S^0) = 1\) at a base point \(S^0\), \(E := X_t(\cdot, S^0)\) and \(E' \ne 0\). Inserting this in \eqref{dn:eq:kpd},
\[
 \psi'(v) A_{t - 1}'(S) = E'(v)\bigl[B(S) + (a^2)'(S)\,E(v)\bigr], \qquad B := \chi a - y a' + (a c)',
\]
where \(B\) cannot depend on \(y\) because no other term does. At a fixed \(S^1\) this reads \(\psi' = E'[B_1 + B_2 E]\) with constants \(B_1, B_2\). Comparing with general \(S\) and using that \(E\) is not constant gives \((a^2)'(S) = B_2 A_{t - 1}'(S)\), so \(a^2 = B_2 A_{t - 1} + \mathrm{const}\) on \(J_{t - 1}\). Since \(a^2 > 0\) and \(A_{t - 1}(J_{t - 1}) = \mathbb{R}\), \(B_2 = 0\). Thus \(a \equiv 1\), \(\psi' = B_1 E'\) with \(B_1 \ne 0\), and \(X_t = a_t\psi + c_t\) with \(a_t = 1/B_1\). Then \(R = \psi'(v)[A_{t - 1}(S) + a_t(y - c_t(S)) - K_t\psi(v)]\), which is \eqref{dn:eq:L}. Integrating \eqref{dn:eq:L} in \(v\) gives \eqref{dn:eq:post}.
\end{proof}

\begin{remark}[relation to Section~\ref{nu:sec:dynamic}]\label{dn:rem:expfam}
Proposition~\ref{dn:prop:expfam} extends Lemma~\ref{nu:lem:kpd} from two auctions to all dates. In the coordinate \(\omega = \psi(v)\) the posterior is a natural exponential family in \(\hat{S}_t\) with a deterministic quadratic term, and the price \(\E[v \mid \hat{S}_t]\) is in general a nonlinear function of \(\hat{S}_t\). The class does not assume that the pricing error \(v - p_t\) is independent of the history, which is hypothesis (ii) of Proposition~\ref{nu:thm:levy-cramer}, and it does not assume that the order is a function of the gap. It assumes smoothness, a nonvanishing derivative in the value, and one insider, which that proposition does not; neither class contains the other.
\end{remark}

\begin{corollary}[gap strategies with a scalar state]\label{dn:cor:gap}
Consider a profile with \(\mathcal{S}_t \in C^1\), \(\partial_y\mathcal{S}_t \ne 0\), in which the conditional law of \(v\) given \(y^t\) depends on \(y^t\) only through \(S_t\) for every \(t\), and \(x_t = X_t(v - p_{t - 1})\) with \(X_t \in C^2(\mathbb{R})\), \(X_t' \ne 0\), for all \(t \ge 1\). Then every \(X_t\) is affine, and if the profile is an equilibrium it is the linear equilibrium of Theorem~U.
\end{corollary}

\begin{proof}
The proof of Proposition~\ref{dn:prop:expfam} is an induction that uses the regularity of the date-\(t\) strategy only in step \(t\). Given the conclusion up to \(t - 1\), the price \(P_{t - 1}\) is the composition of \(A_{t - 1} \in C^1(J_{t - 1})\) with the mean of the family \eqref{dn:eq:post}, which is smooth in the canonical statistic; hence \((v, S) \mapsto X_t(v - P_{t - 1}(S))\) and its derivative in \(v\) are \(C^1\), and step \(t\) applies. For \(t \ge 2\), \eqref{dn:eq:expfam} reads \(X_t(v - P_{t - 1}(S)) = a_t\psi(v) + c_t(S)\) on \(\mathbb{R} \times J_{t - 1}\). In the canonical coordinate \(P_{t - 1}' = \Cov(v, \psi(v) \mid \hat{S}_{t - 1}) \ne 0\), because \(\psi\) is strictly monotone and the posterior is not degenerate; hence \(P_{t - 1}'(S) \ne 0\) on \(J_{t - 1}\). Applying \(\partial_S\) and then \(\partial_v\) gives \(X_t''(v - P_{t - 1}(S))\,P_{t - 1}'(S) = 0\), so \(X_t'' \equiv 0\). Then \(a_t\psi' = X_t'\) is constant, \(\psi\) is affine, and \(X_1 = \psi\) is affine. The profile belongs to the affine Markov class and Theorem~\ref{thm:law3-affine} applies.
\end{proof}

\subsection{Orders that are affine in the value with price-dependent coefficients}

\begin{theorem}[conditionally affine strategies]\label{dn:thm:condaffine}
Consider a regular equilibrium in which the price is the public state, \(p_t = P_t(p_{t - 1}, y_t)\) with \(P_t \in C^1(\mathbb{R}^2)\), and
\[
 x_t = \beta_t(p_{t - 1})\,v + c_t(p_{t - 1}), \qquad \beta_t, c_t \in C^2(\mathbb{R}), \quad \beta_t \ne 0 .
\]
No assumption is made on how the slope \(\beta_t\) and the intercept \(c_t\) depend on the price, and none on the shape of \(P_t\) or of the posterior. Then \(\beta_t\) is constant, \(c_t\) is affine, and the equilibrium is the linear equilibrium of Theorem~U.
\end{theorem}

\begin{proof}
\emph{Step 1: scalar state.} By Lemma~\ref{dn:lem:tweedie}, applied at every date, the posterior at every date is a function of the price. Moreover \(\partial_y P_t = \beta_t(p_{t - 1})\Var(v \mid y^{t - 1}, y_t) \ne 0\). Proposition~\ref{dn:prop:expfam} applies with \(S_t = p_t\) and \(\psi(v) = \beta_1(0)\,v + c_1(0)\), which is affine. Hence \(\beta_t \equiv b_t := a_t\beta_1(0)\) is constant, and by \eqref{dn:eq:post} the posterior is Gaussian with a deterministic variance \(\Sigma_t\). Put \(\eta_t(p) := b_t p + c_t(p)\), the order expected by the market maker at the price \(p\). Then
\[
 x_t = b_t(v - p_{t - 1}) + \eta_t(p_{t - 1}), \qquad p_t = p_{t - 1} + \lambda_t\bigl(y_t - \eta_t(p_{t - 1})\bigr), \qquad \lambda_t = \frac{b_t\Sigma_{t - 1}}{b_t^2\Sigma_{t - 1} + 1},
\]
and \(r_t := \Sigma_t/\Sigma_{t - 1} = 1 - \lambda_t b_t \in (0, 1)\). For \(t \ge 2\) the price \(p_{t - 1}\) has full support.

\emph{Step 2: envelope.} Write \(w = v - p\) and let the insider choose \(\xi = x - \eta_t(p)\). The one-step objective is
\[
 \Phi_t(\xi; v, p) = \E_u\Bigl[\bigl(\eta_t(p) + \xi\bigr)\bigl(w - \lambda_t(\xi + u)\bigr) + q\,V_{t + 1}\bigl(v,\, p + \lambda_t(\xi + u)\bigr)\Bigr],
\]
with maximizer \(\xi = b_t w\). Then \(\lambda_t\partial_p\Phi_t - \partial_\xi\Phi_t = (\lambda_t\eta_t'(p) - 1)(w - \lambda_t\xi)\), the terms with \(V_{t + 1}\) and with \(\eta_t + \xi\) cancelling. At the maximizer \(\partial_\xi\Phi_t = 0\) and \(w - \lambda_t\xi = r_t w\), so the envelope formula gives
\begin{equation}\label{dn:eq:env}
 \partial_p V_t(v, p) = \Bigl(\eta_t'(p) - \frac{1}{\lambda_t}\Bigr) r_t\,(v - p) \qquad (t \ge 2).
\end{equation}

\emph{Step 3: the first-order condition determines \(\eta_t\).} Let \(t \ge 2\) and \(z := p + \lambda_t b_t w\), so that the next price is \(z + \lambda_t u\) and \(v - z = r_t w\). Inserting \eqref{dn:eq:env} at \(t + 1\) in \(\partial_\xi\Phi_t = 0\) gives, for all \((v, p) \in \mathbb{R}^2\),
\[
 (r_t - \lambda_t b_t)\,w - \lambda_t\eta_t(p) + q\lambda_t r_{t + 1}\bigl[r_t w\,g_0(z) - \lambda_t g_1(z)\bigr] = 0,
\]
where \(g_0(z) := \E_u[\eta_{t + 1}'(z + \lambda_t u)] - 1/\lambda_{t + 1}\) and \(g_1(z) := \E_u[u\,\eta_{t + 1}'(z + \lambda_t u)]\). Since \(p = z - (1 - r_t) w\),
\begin{equation}\label{dn:eq:etaid}
 \eta_t\bigl(z - (1 - r_t) w\bigr) = w\,F(z) + G(z) \qquad \text{for all } (z, w) \in \mathbb{R}^2,
\end{equation}
with \(F := (r_t - \lambda_t b_t)/\lambda_t + q r_{t + 1} r_t g_0\) and \(G := -q r_{t + 1}\lambda_t g_1\). Fix \(z\). As \(w\) runs over \(\mathbb{R}\) so does \(p = z - (1 - r_t) w\), because \(1 - r_t = \lambda_t b_t \ne 0\), and \eqref{dn:eq:etaid} shows that \(\eta_t\) is an affine function of \(p\).

\emph{Step 4.} For \(t \ge 2\), \(x_t = b_t(v - p_{t - 1}) + \eta_t(p_{t - 1})\) with \(\eta_t\) affine, and \(x_1 = \beta_1(0)\,v + c_1(0)\). The strategy is affine Markov with deterministic coefficients, and Theorem~\ref{thm:law3-affine} gives the conclusion.
\end{proof}

\begin{remark}[the mechanism]\label{dn:rem:shading}
If the market maker expects a public order \(\eta\) at one date and the continuation is the linear equilibrium of Theorem~U with coefficients \(\beta_t\), \(\lambda_t\) and \(r = r_1^*(q)\), the insider's best reply at that date is \(\beta_t w - r\eta\) in excess of \(\eta\), that is, the total order \(\beta_t w + (1 - r)\eta\): only the fraction \(1 - r = \lambda_t\beta_t \in (0, \frac{1}{2})\) of the expected public order is executed, and following \(\eta\) costs \(\lambda_t(1 - A)(r\eta)^2\) with \(A = (2r - 1)/2r\). A posited public component is therefore not self-confirming unless it vanishes. Step~3 is the form this takes when all dates are perturbed at once.
\end{remark}

\subsection{Orders that are affine in a nonlinear coordinate of the value}

In the class of Proposition~\ref{dn:prop:expfam} use the canonical statistic as the state, write \(S\) for \(\hat{S}\), \(I := \psi(\mathbb{R})\), \(\rho := \psi^{-1} : I \to \mathbb{R}\), \(P_t(S) = \E[v \mid S_t = S]\) and \(Q_t := T_{a_t} P_t\). An order \(x\) at the state \(S\) moves the state to \(S + a_t(x - c_t(S)) + a_t u\).

\begin{lemma}[first-order system of the exponential-family class]\label{dn:lem:E1}
In a regular equilibrium of the class of Proposition~\ref{dn:prop:expfam}, for all \(t \ge 2\), \(S \in \mathbb{R}\) and \(v \in \mathbb{R}\), with \(\omega = \psi(v)\) and \(z = S + a_t^2\omega\),
\begin{align}
 \partial_S V_t(v, S) &= \Bigl(c_t'(S) - \frac{1}{a_t}\Bigr)\bigl(v - Q_t(z)\bigr), \label{dn:eq:envS}\\
 0 &= \frac{1}{a_t}\bigl(v - Q_t(z)\bigr) - \bigl(c_t(S) + a_t\omega\bigr) Q_t'(z) \notag\\
 &\quad + q\,\E_u\Bigl[\Bigl(c_{t + 1}'(z + a_t u) - \frac{1}{a_{t + 1}}\Bigr)\Bigl(v - Q_{t + 1}\bigl(z + a_t u + a_{t + 1}^2\omega\bigr)\Bigr)\Bigr]. \label{dn:eq:E1}
\end{align}
\end{lemma}

\begin{proof}
With \(m := a_t(x - c_t(S))\) the objective is \(\Phi = (c_t(S) + m/a_t)(v - Q_t(S + m)) + q\,(T_{a_t} V_{t + 1}(v, \cdot))(S + m)\), maximized at \(m = a_t^2\omega\). Then \(\partial_S\Phi - \partial_m\Phi = (c_t'(S) - 1/a_t)(v - Q_t(S + m))\), which with \(\partial_m\Phi = 0\) and the envelope formula is \eqref{dn:eq:envS}; this is the identity \eqref{nu:eq:dyn-envelope}. Inserting \eqref{dn:eq:envS} at \(t + 1\) into \(\partial_m\Phi = 0\) gives \eqref{dn:eq:E1}.
\end{proof}

\begin{theorem}[\(\psi\)-affine strategies]\label{dn:thm:psiaffine}
Consider a regular equilibrium of the class of Proposition~\ref{dn:prop:expfam} with \(\psi \in C^2\), in which the public component is affine in the canonical statistic: \(c_t(S) = c_t^0 + \gamma_t S\) for all \(t \ge 2\). Thus \(x_t = a_t\psi(v) + \gamma_t\hat{S}_{t - 1} + c_t^0\) with an arbitrary coordinate \(\psi\), nonlinear prices \(P_t\) and a posterior whose shape may depend on the history. Then \(\psi\) is affine and the equilibrium is the linear equilibrium of Theorem~U.
\end{theorem}

\begin{proof}
Let \(t \ge 2\), \(a = a_t\), \(b = a_{t + 1}\), \(R_t := T_a Q_{t + 1} = T_a T_b P_{t + 1}\) and
\[
 \alpha_t := \frac{1}{a_t} + q\Bigl(\gamma_{t + 1} - \frac{1}{a_{t + 1}}\Bigr).
\]
With \(v = \rho(\omega)\) and \(c_t(S) + a\omega = c_t^0 + \gamma_t z + a(1 - \gamma_t a)\omega\), \eqref{dn:eq:E1} reads
\begin{equation}\label{dn:eq:E1aff}
 \alpha_t\,\rho(\omega) = \frac{1}{a} Q_t(z) + \bigl(c_t^0 + \gamma_t z + a(1 - \gamma_t a)\omega\bigr) Q_t'(z) + q\Bigl(\gamma_{t + 1} - \frac{1}{b}\Bigr) R_t\bigl(z + b^2\omega\bigr)
\end{equation}
for all \(z \in \mathbb{R}\) and \(\omega \in I\). The functions \(Q_t\) and \(R_t\) are smooth. Differentiating twice in \(\omega\),
\begin{equation}\label{dn:eq:E1dd}
 \alpha_t\,\rho''(\omega) = q\Bigl(\gamma_{t + 1} - \frac{1}{b}\Bigr) b^4\,R_t''\bigl(z + b^2\omega\bigr) \qquad (z \in \mathbb{R},\ \omega \in I).
\end{equation}

\emph{Case A: \(\alpha_t \ne 0\) for some \(t \ge 2\).} The left side of \eqref{dn:eq:E1dd} does not depend on \(z\), so the right side is constant: if \(\gamma_{t + 1} = 1/b\) it is zero, and otherwise \(R_t''\) is constant on \(\mathbb{R}\). Hence \(\rho''\) is constant on \(I\) and \(\rho\) is a polynomial of degree at most two. A strictly monotone bijection from an interval onto \(\mathbb{R}\) that is a polynomial of degree at most two is affine.

\emph{Case B: \(\alpha_t = 0\) for all \(t \ge 2\).} Then \(\gamma_{t + 1} \ne 1/a_{t + 1}\), since otherwise \(\alpha_t = 1/a_t \ne 0\), and \eqref{dn:eq:E1dd} gives \(R_t'' \equiv 0\). So \(T_{\sqrt{a^2 + b^2}} P_{t + 1}\) is affine. Gaussian smoothing maps affine functions to affine functions bijectively, and it is injective on continuous functions \(f\) with \(T_c|f| < \infty\), because \(e^{z^2/2c^2}(T_c f)(z)\) is a two-sided Laplace transform of \(f(x) e^{-x^2/2c^2}\). Hence \(P_{t + 1}\) is affine for every \(t \ge 2\); write \(P_j(S) = \kappa_j S + d_j\) for \(j \ge 3\). Here \(\kappa_j = \Cov(\rho(\omega), \omega \mid S) \ne 0\) because \(\rho\) is strictly monotone. The martingale property \(\E[p_4 \mid y^3] = p_3\) and \(S_4 = S_3 + a_4^2\omega + a_4 u_4\) give
\[
 \kappa_4\bigl(S + a_4^2\,\E[\omega \mid S_3 = S]\bigr) + d_4 = \kappa_3 S + d_3 ,
\]
so \(\E[\omega \mid S_3 = S] = (\log Z_3)'(S)\) is affine in \(S\). Then \(Z_3(S)/Z_3(0) = e^{m_0 S + m_1 S^2/2}\), with \(m_1 > 0\) the conditional variance of \(\omega\), is the moment generating function of the probability measure \(e^{-K_3\omega^2/2}\gamma_\psi(d\omega)/Z_3(0)\), where \(\gamma_\psi\) is the law of \(\omega = \psi(v)\). That measure is therefore Gaussian, so \(\gamma_\psi\) is Gaussian, and \(\psi\), a continuous strictly monotone map that carries one nondegenerate Gaussian law to another, is affine.

In both cases \(\psi\) is affine. Then the posterior is Gaussian, \(P_{t - 1}\) is affine with nonzero slope, \(\hat{S}_{t - 1}\) is an affine function of \(p_{t - 1}\), and the strategy is affine Markov. Theorem~\ref{thm:law3-affine} applies.
\end{proof}

\section{What is missing for a full discrete-time theorem}\label{dn:sec:obstruction}

The three discrete statements bracket the open case from three sides. Items (O1) and (O2) below are precise open questions; Lemma~\ref{dn:lem:lattice} in (O1) is proved.

\paragraph{(O1) Does a Markov price force a scalar state when the order is nonlinear in the value?}
Let the price be Markov, \(p_t = P_t(p_{t - 1}, y_t)\), and let the insider's order \(X_t(v, p_{t - 1})\) be strictly increasing in \(v\). Rationality requires that two histories with the same price \(p_{t - 1}\) and posteriors \(\pi, \pi'\) have the same regression function \(y \mapsto \E[v \mid X_t(v, p_{t - 1}) + u = y]\). In the coordinate \(w = X_t(v, p_{t - 1})\), with \(a := X_t(\cdot, p_{t - 1})^{-1}\), \(m(dw) := e^{-w^2/2}\pi(X_t \in dw)\) and \(m'\) likewise, this says
\begin{equation}\label{dn:eq:conv}
 \mathcal{L}[a\,m] \cdot \mathcal{L}[m'] = \mathcal{L}[a\,m'] \cdot \mathcal{L}[m], \qquad \text{equivalently} \qquad (a\,m) * m' = (a\,m') * m ,
\end{equation}
where \(\mathcal{L}\) is the two-sided Laplace transform. The question is whether \eqref{dn:eq:conv} implies \(m' \propto m\). If it does for the strategies of an equilibrium, the posterior is a function of the price, Proposition~\ref{dn:prop:expfam} applies, and uniqueness among Markov pricing rules reduces to (O2). For affine \(a\) the answer is yes (Lemma~\ref{dn:lem:tweedie}). It is also yes on finite lattices.

\begin{lemma}[identifiability on a lattice]\label{dn:lem:lattice}
Let \(a_0 < a_1 < \dots < a_N\), and let \(m, m'\) be nonnegative measures on \(\{0, 1, \dots, N\}\) with \(m_0 > 0\), \(m_0' > 0\) and
\[
 \sum_{i + j = k} (a_i - a_j)\,m_i'\,m_j = 0 \qquad \text{for } k = 0, \dots, 2N .
\]
Then \(m' = (m_0'/m_0)\,m\).
\end{lemma}

\begin{proof}
Put \(\varsigma := m_0'/m_0\) and use induction on \(k \le N\). If \(m_i' = \varsigma m_i\) for \(i < k\), the terms with \(0 < i, j < k\) in the \(k\)-th equation are \(\varsigma(a_i - a_j) m_i m_j\) and cancel in pairs. The remaining two terms give \((a_k - a_0)(m_k' m_0 - m_0' m_k) = 0\), so \(m_k' = \varsigma m_k\).
\end{proof}

The lemma uses the lowest point of the support, which a posterior with full support on \(\mathbb{R}\) does not have. For diffuse laws and nonlinear \(a\) we have neither a proof nor a counterexample. This is the first gap: without an answer, a Markov price with a nonlinear order could in principle be rational while the posterior depends on more of the history than the price.

\paragraph{(O2) The exponential-family class with both nonlinearities.}
Within the class of Proposition~\ref{dn:prop:expfam} the equilibrium conditions are the system \eqref{dn:eq:E1} for \(t \ge 2\): one identity in two variables per date, in the unknown functions \(\psi\) and \(c_t\) and the numbers \(a_t\), with \(P_t\) determined by \(\psi\) through \eqref{dn:eq:post}. Theorem~\ref{dn:thm:condaffine} solves it when \(\psi\) is affine (then \(c_t\) must be affine) and Theorem~\ref{dn:thm:psiaffine} when the \(c_t\) are affine (then \(\psi\) must be affine). When both are nonlinear, the term \(c_t(z - a_t^2\omega) Q_t'(z)\) and the convolution with \(c_{t + 1}'\) in \eqref{dn:eq:E1} no longer separate, and differentiation in \(\omega\) does not close the system. The count of two-variable identities against one-variable unknowns suggests rigidity, but this is not a proof. A numerical search at one date (Section~\ref{dn:sec:numerics}) finds no exact solution with nonlinear \(\psi\) and drifts toward the corner \(\alpha_t \to 0\), \(a_t \to 0\), where the first-order condition degenerates into an indifference condition. That corner is Case~B of Theorem~\ref{dn:thm:psiaffine}; it is excluded there by an argument across dates, not at one date, and it is the discrete trace of the continuous-time limit in which the insider's problem is linear in the trading rate (Remark~\ref{nu:prop:obstructions}(c)).

\paragraph{(O3) Why continuous time is different.}
In continuous time the insider's problem is linear in the control, and finiteness of the value forces \(J_p = -(v - p)/\lambda\) identically. This one identity makes every smooth Markov rule a function of the Gaussian statistic \(\Xi\) (Proposition~\ref{dn:prop:reduction}); no analogue of (O1) arises, and the remaining freedom is one nondecreasing function \(h_\infty\), which optimality and rationality determine by transport. In discrete time the first-order condition is one equation in the order and gives no pointwise identity for the value function; the scalar state has to be obtained from rationality, which is where (O1) enters.

\paragraph{(O4) Not covered in either setting.}
Pricing rules that depend on the path of the order flow beyond a scalar state; value functions that are not classical solutions in continuous time; equilibria that fail Assumption~\ref{dn:ass:reg} in discrete time; mixed strategies; more than one insider, in discrete and in continuous time.

\section{Numerical checks of the dynamic one-insider statements}\label{dn:sec:numerics}

The following checks of the identities used in Sections~\ref{dn:sec:ct} to~\ref{dn:sec:obstruction} were run in double precision with fixed seeds (code in the companion repository). None of the numbers is used in a proof.

\paragraph{Continuous time} (\(\sigma = 1.3\), \(\nu = 0.7\), \(\Sigma_0 = 2\), so \(\tau_\infty = 1.207143\)).
\begin{enumerate}
\item[(C1)] For the two nonlinear caloric functions of Remark~\ref{dn:rem:compare} (\(\varepsilon = 0.4\) and \(0.3\)), \(\lambda\) defined by \eqref{dn:eq:rep} satisfies \eqref{dn:eq:pde} with relative finite-difference residual at most \(3\times 10^{-7}\) over 40 random points; a control rule that is not of this form has residual \(0.08\). For the cubic example the function \(\mathcal{J}^*(\tau, z; v) = \E\,j(z + W_{\tau_\infty - \tau}; v)\), \(j(x; v) = \int_x^{x^*}(v - h_\infty)\) with \(h_\infty(x^*) = v\), satisfies the two identities of \eqref{dn:eq:calJ} to \(7.5\times 10^{-7}\).
\item[(C2)] In the clock \(\tau\), against the cubic rule, the strategy that steers the signal to \(h_\infty^{-1}(v)\) earns \(2.087 \pm 0.008\), \(1.404 \pm 0.007\) and \(3.152 \pm 0.011\) at \(v = -1.5,\ 0.4,\ 2.5\) (40\,000 simulated paths, 4\,000 steps), against \(\mathcal{J}^*(0, 0; v) = 2.084,\ 1.401,\ 3.147\). Three other strategies earn between \(1.09\) and \(3.06\), in each case less.
\item[(C3)] Under that strategy the terminal signal \(h_\infty^{-1}(v)\) has variance \(0.843\) at \(\varepsilon = 0.1\) and \(0.567\) at \(\varepsilon = 0.4\), against the value \(\tau_\infty = 1.207\) that rationality requires; equality holds at \(\varepsilon = 0\). This is the content of Step~3.
\item[(C4)] For a Bernoulli value with \(\Pr(v = 1) = 0.3\) the rule \eqref{dn:eq:hF} agrees with \(\sigma^{-1}\sqrt{2\nu}\,\varphi(\Phi^{-1}(p))\) to \(3.3\times 10^{-14}\) at four dates and five prices, and \(\lambda\lambda'' + 2\nu/\sigma^2\) vanishes to \(1.2\times 10^{-6}\) by finite differences.
\item[(C5)] For the linear rule, \(\E\,J(0, 0; v) = \sigma\sqrt{\Sigma_0/2\nu} = 1.5537971921\); the discrete ceiling \(G_\Delta\) of Chapter~\ref{sec:strategic} equals \(1.55374\) at \(\Delta = 10^{-4}\).
\end{enumerate}

\paragraph{Discrete time} (\(q = 0.8\), \(r = r_1^*(q) = 0.770568\)).
\begin{enumerate}
\item[(D1)] At \(\eta \equiv 0\) the first-order identity of Step~3 of the proof of Theorem~\ref{dn:thm:condaffine} is the root equation \(2r - 1 = q r^{3/2}\) (residual \(10^{-16}\)).
\item[(D2)] The one-step best reply of Remark~\ref{dn:rem:shading}, by direct maximization, equals \(\beta_t w - r\eta\) to \(10^{-8}\), and the loss from following \(\eta\) equals \(\lambda_t(1 - A)(r\eta)^2\) to six digits.
\item[(D3)] The identity in the proof of Lemma~\ref{dn:lem:tweedie} holds to \(3\times 10^{-11}\); a Gaussian prior and a two-component mixture with the same mean and variance have regression functions that differ by up to \(0.22\).
\item[(D4)] With slope \(1 + 0.5\tanh p_1\) at the second auction, two histories with the same price \(p_2 = 0.4\) have posterior variances \(0.386\) and \(0.256\) and date-3 prices that differ by \(0.082\) at the same \(y_3\). A price-dependent slope is thus incompatible with a Markov price in this example, in line with Theorem~\ref{dn:thm:condaffine}.
\item[(D5)] In canonical coordinates the linear equilibrium satisfies \eqref{dn:eq:E1} at date 2 to \(1.3\times 10^{-12}\) over 60 random points, with \(\alpha_2 = 0.0778 > 0\); a \(5\%\) error in \(\gamma_3\) gives a residual \(0.021\).
\item[(D6)] For \(\psi(v) = b_1 v + \vartheta\tanh v\), minimizing the root mean square of \(a_2\) times the residual of \eqref{dn:eq:E1} at date 2 over \((b_1, a_2, a_3, \gamma_2, c_2^0, \gamma_3)\) gives \(5\times 10^{-13}\) at \(\vartheta = 0\) and \(2.2\times 10^{-4}\), \(1.4\times 10^{-3}\), \(2.4\times 10^{-3}\) at \(\vartheta = 0.2,\ 0.5,\ 1\) in the box \(a_2, a_3 \ge 0.5\); for \(\vartheta > 0\) every minimizer sits on the boundary \(a_2 = 0.5\) with \(|\alpha_2| \le 0.06\). In the larger box \(a_2, a_3 \ge 0.05\) the residual falls to between \(1.9\times 10^{-5}\) and \(2.7\times 10^{-5}\) with \(|\alpha_2| \le 1.2\times 10^{-4}\) and smaller \(a_2, a_3\). This is one date with six free parameters and is weak evidence only; it shows where a counterexample to (O2) would have to be sought.
\end{enumerate}
\par\endgroup

\chapter[Non-Gaussian fundamentals at a positive interval]{Non-Gaussian fundamentals at a positive auction interval}\label{app:nongaussian_limits}

\noindent
Chapter~\ref{ch:nongaussian} solves the one-insider game with a
non-Gaussian fundamental in continuous time and the binary game with
several insiders numerically. This appendix contains what is known about
the discrete game at a positive auction interval \(\Delta\). It has five
sections of different logical status.
Section~\ref{mod:n1} is a theorem for one insider and every law with
finite variance: an explicit profile with exact Bayesian pricing is an
\(\varepsilon\)-equilibrium with \(\varepsilon\) of order \(\Delta\), and
its rent and error converge to the continuous-time values
\(\kappa G_{\max}\) and \(\phi^*\). Section~\ref{mod:br} proves
inequalities for the binary game with \(n\) insiders: an unconditional
bound of the rent by the price error, and a conditional bound
\(\pi_2=O(\Delta^{1/10})\) for the duopoly under two structural
hypotheses on the equilibrium. Section~\ref{mod:ba} is a formal matched
expansion, not a proof, which gives the duopoly rent the order
\(\Delta^{1/3}\). Section~\ref{bd:sec:d4} improves the conditional bound
to \(\pi_2=O(\Delta^{1/6})\) under one-sided hypotheses, and proves the
fourth-order balance of the expansion, with an explicit remainder, for
profiles with a constant signal size; the passage from such profiles to
an equilibrium is reduced to one inequality, which is verified
numerically and not proved. Section~\ref{be:sec:exact} returns to one
insider with a binary value at fixed \(\Delta>0\): it proves that the
last auction has a unique pure equilibrium in closed form at every
public belief, that the two-auction game with a position limit in the
first auction has an exact equilibrium, and that approximate equilibria
are stable at fixed \(\Delta\) (rate \(\sqrt\varepsilon\) in the last
auction), while isolating the two obstructions that keep three or more
auctions and the infinite horizon open. Outside one auction
(Proposition~\ref{bl:prop:binary} at the symmetric prior,
Theorem~\ref{be:thm:last} at every belief for \(n=1\)) and two binary
one-insider auctions with a first-auction position limit
(Theorem~\ref{be:thm:two}), existence of an exact equilibrium of the
discrete game with Gaussian noise trade remains open. For
finitely many auctions with finitely supported value and noise trade,
existence in mixed strategies is proved by \citet{kuhnlorenz2025}; the
noise trade of this appendix is Gaussian and that case is not covered
there.
\par\medskip

% ===== module n1 =====
\begingroup
\providecommand{\E}{}\renewcommand{\E}{\mathbb E}
\providecommand{\R}{}\renewcommand{\R}{\mathbb R}
\providecommand{\Var}{}\renewcommand{\Var}{\operatorname{Var}}
\providecommand{\cH}{}\renewcommand{\cH}{\mathcal H}
\providecommand{\cP}{}\renewcommand{\cP}{\mathcal P}
\providecommand{\Agg}{}\renewcommand{\Agg}{\mathrm{Agg}}
\providecommand{\rme}{}\renewcommand{\rme}{\mathrm e}
\providecommand{\tW}{}\renewcommand{\tW}{\widetilde W}
\section{One insider: exact-pricing approximate equilibria at every auction interval}\label{mod:n1}

\noindent
Theorem~\ref{ng:thm:ct} and Corollary~\ref{ng:cor:extremal} give the
continuous-time one-insider rent \(\kappa(F)\,G_{\max}\) and the
lifetime-weighted error \(\phi^*(F)\ge\tfrac13\). Outside the normal law
the discrete game has no closed form and no existence theorem, so these
numbers are not known to be limits of discrete equilibria. This section
proves the following substitute. For every law \(F\) with finite variance
and every auction interval \(\Delta>0\) there is an explicit strategy and
price rule, the Gaussianized profile, such that
(i) the price is the exact conditional expectation of the value given the
order flow;
(ii) no admissible strategy of the insider (randomized, history
dependent, of any size) raises her expected profit by more than
\(4\nu\Delta\cdot\kappa G_{\max}\);
(iii) the rent lies in \([(1-4\nu\Delta)\kappa G_{\max},\,\kappa G_{\max})\),
and the lifetime-weighted error exceeds \(\phi^*\) by at most
\(5\nu\Delta\) when \(\nu\Delta\le\tfrac1{10}\).
The proof constructs a supersolution of the insider's Bellman equation
from the gap in the Fenchel--Young inequality for a Gaussian-smoothed
potential. The same construction gives the continuous-time value function
of Theorem~\ref{ng:thm:ct} in closed form (Remark~\ref{n1:rem:ct}).
Existence of exact discrete equilibria on general horizons and
convergence of exact equilibria as \(\Delta\downarrow0\) are not proved;
Sections~\ref{n1:sec:exact} and~\ref{be:sec:exact} state what is proved
for one and two binary auctions and what blocks longer horizons.

\emph{Notation.} In this section \(k\in(0,\tfrac12)\) is the one-step
contraction of the posterior variance (the root of \eqref{n1:eq:root}),
not an entry cost; \(P_\tau\) is a Gaussian smoothing of \(h\), so that
the function \(H(t,\cdot)\) of Theorem~\ref{ng:thm:ct} is \(P_{S_t}\);
and \(\Gamma_\tau\) is the Fenchel--Young gap. The letters
\(D=\nu\Delta\), \(q\), \(s\), \(h\), \(c_j\), \(w_j\), \(\kappa\),
\(\phi^*\) and \(G_{\max}\) are those of Chapter~\ref{ch:nongaussian}.

\subsection{The mechanism}

In continuous time the insider of Theorem~\ref{ng:thm:ct} is indifferent
between all trading rates. This indifference permits the Gaussianization
\(v=h(\xi)\): she may trade as if her information were the normal variable
\(\xi\), which makes the filter Gaussian for every law of \(v\). In
discrete time the indifference is lost. Each order moves the price
against itself and the stage problem is strictly concave, so that for a
law with atoms a best response does not use the auxiliary variable
\(\xi\). The Gaussianized profile is therefore not expected to be an
equilibrium of the discrete game (numerically it is not, Numerical
result~\ref{n1:num:dp}).

The loss of indifference can be bounded for every law at once. The
insider's value against the Gaussianized price rule admits an explicit
supersolution, the Fenchel--Young gap of the Gaussian-smoothed potential
of \(h\). One step of the Bellman operator maps this gap below itself,
and the only property of the price used is that it is nondecreasing in
the state. The supersolution exceeds what the Gaussianized strategy earns
by the factor \((1-k)^{-2}\), where \(k\le2\nu\Delta\). Hence the
Gaussianized profile is an \(\varepsilon\)-equilibrium with exact Bayesian
pricing and relative \(\varepsilon\) of order \(\Delta\), and its rent and
error are explicit (Theorem~\ref{n1:thm:main}).

\subsection{The discrete game}\label{n1:sec:game}

\paragraph{Primitives.} The value \(v\) has law \(F\) with mean zero and
variance \(\Sigma_0\in(0,\infty)\). Let \(\xi\sim N(0,1)\) and
\(h=F^{-1}\circ\Phi\), nondecreasing, so that \(h(\xi)\sim F\); when \(F\)
has atoms, \(\xi\) is drawn from \(N(0,1)\) conditional on \(h(\xi)=v\).
Put
\[
 c_1=\E[\xi\,h(\xi)]>0,\qquad \kappa=\frac{c_1}{\sqrt{\Sigma_0}}\in(0,1],\qquad
 \cH(x)=\int_0^xh(u)\,du .
\]
\(\cH\) is convex and \(h\) is one of its subgradients. The value is
announced at \(L\sim\mathrm{Exp}(\nu)\). Auctions take place at
\(\Delta,2\Delta,\dots\); auction \(t\) takes place if \(L>t\Delta\), with
probability \(q^t\), \(q=\rme^{-D}\), \(D=\nu\Delta\). Noise orders are
\(u_t\sim N(0,s^2)\), \(s=\sigma\sqrt\Delta\), independent of everything
else. The insider submits \(x_t\); the flow is \(y_t=x_t+u_t\); the price
is \(p_t\). We write \(G_{\max}=\sigma\sqrt{\Sigma_0/(2\nu)}\), so that
\(\kappa G_{\max}=c_1\sigma/\sqrt{2\nu}\).

\paragraph{Strategies and payoffs.} A \emph{price rule} is a sequence of
measurable maps \(\mathfrak p_t:\R^t\to\R\), \(p_t=\mathfrak p_t(y_1,\dots,y_t)\).
An insider \emph{strategy} \(X\) is a sequence of measurable maps
\(x_t=X_t(v,\omega,y_1,\dots,y_{t-1})\), where \(\omega\) is any private
randomization drawn at time \(0\) (it includes \(\xi\)). Since she knows
her own orders she knows \(u_1,\dots,u_{t-1}\). A strategy is
\emph{admissible} against \(\mathfrak p\) if \(\E|x_t(v-p_t)|<\infty\) for
every \(t\) (integrable gains in every auction; orders need not be
bounded). Conditional on the first auction taking place, the payoff is
\[
 U(X;\mathfrak p)=\limsup_{T\to\infty}\sum_{t=1}^Tq^{t-1}\,\E\bigl[x_t\,(v-p_t)\bigr],
\]
and the ex ante rent is \(\Agg=q\,U\). The normalized lifetime-weighted
error is \(f=(1-q)\allowbreak\sum_{t\ge0}q^t\,\E[(v-p_t)^2]/\Sigma_0\), \(p_0=0\).

\begin{definition}[exact-pricing \(\varepsilon\)-equilibrium]\label{n1:def:eps}
A pair \((X,\mathfrak p)\) with \(X\) admissible is an \emph{exact-pricing
\(\varepsilon\)-equilibrium} if
\begin{enumerate}
\item[(a)] \(\mathfrak p_t(y_1,\dots,y_t)=\E[v\mid y_1,\dots,y_t]\) almost
surely for every \(t\), under the flow law generated by \(X\); and
\item[(b)] \(q\,U(X';\mathfrak p)\le q\,U(X;\mathfrak p)+\varepsilon\) for
every strategy \(X'\) admissible against \(\mathfrak p\).
\end{enumerate}
For \(\varepsilon=0\) this is an equilibrium of the one-insider game of
Section~\ref{ng:sec:setting}, with private randomization allowed and
deviations restricted to admissible strategies.
\end{definition}

The market maker's condition is imposed exactly. Only the insider's
optimality is relaxed, and it is relaxed against all deviations:
randomized, history-dependent, of any size. Because the noise has full
support, no flow history is off the equilibrium path and (a) defines
\(\mathfrak p_t\) everywhere up to null sets.

\subsection{The Gaussian skeleton}

\begin{lemma}[root and constants]\label{n1:lem:root}
For every \(q\in(0,1)\) the equation
\begin{equation}\label{n1:eq:root}
 q=\frac{1-2k}{(1-k)^{3/2}}
\end{equation}
has exactly one root \(k\in(0,\tfrac12)\), and \(k\le2D\). Put \(r=1-k\) and,
for \(t\ge1\),
\[
 S_t=r^t,\qquad \lambda_t=\frac{\sqrt{k(1-k)S_{t-1}}}{s},\qquad
 \beta_t=\frac{k}{\lambda_t},\qquad T_t=(1-k^2)\,S_{t-1},\qquad
 a=\frac{q}{\sqrt r}=\frac{1-2k}{(1-k)^2}.
\]
Then \(S_t<T_t<S_{t-1}\), \(\lambda_t^2s^2=T_t-S_t\),
\(\lambda_{t+1}=\sqrt r\,\lambda_t\), \(q\lambda_t/\lambda_{t+1}=a\in(0,1)\),
and \(\lambda_t=\beta_tS_{t-1}/(\beta_t^2S_{t-1}+s^2)\).
\end{lemma}
\begin{proof}
The right side of \eqref{n1:eq:root} decreases strictly from \(1\) to \(0\) on
\([0,\tfrac12]\), since its logarithmic derivative is
\(-\tfrac2{1-2k}+\tfrac3{2(1-k)}<0\). Along the root, \(D=-\ln q=\tfrac32\ln(1-k)-\ln(1-2k)\) is a function of
\(k\) with \(D(0)=0\) and
\(D'(k)=\tfrac2{1-2k}-\tfrac3{2(1-k)}\ge\tfrac12\), because
\(D'(0)=\tfrac12\) and \(D''>0\); hence \(D\ge k/2\). The identities are
direct: \(\beta_t^2S_{t-1}=ks^2/(1-k)\), so
\(\beta_t^2S_{t-1}+s^2=s^2/(1-k)\) and
\(\beta_tS_{t-1}(1-k)/s^2=k(1-k)S_{t-1}/(\lambda_ts^2)=\lambda_t\); and
\(T_t-S_t=S_{t-1}\bigl((1-k^2)-(1-k)\bigr)=k(1-k)S_{t-1}\). Finally
\(a=1-k^2/(1-k)^2\in(0,1)\).
\end{proof}

For the normal law, \eqref{n1:eq:root} is the root equation of the linear
equilibrium with \(n=1\) (Theorem~U of Chapter~\ref{sec:strategic}), in the variable
\(k=1-r_1^*\); as \(\Delta\downarrow0\), \(k=2D+O(D^2)\).

For \(\tau\in[0,1]\) define the Gaussian smoothings
\[
 \cP_\tau(w)=\E\,\cH\bigl(w+\sqrt\tau\,\zeta\bigr),\qquad
 P_\tau(w)=\E\,h\bigl(w+\sqrt\tau\,\zeta\bigr),\qquad\zeta\sim N(0,1).
\]

\begin{lemma}[smoothings]\label{n1:lem:smooth}
Let \(\E[h(\xi)^2]<\infty\). For every \(\tau\in[0,1]\) and \(w\in\R\),
\(\cP_\tau(w)\) and \(P_\tau(w)\) are finite; \(\cP_\tau\) is convex,
\(P_\tau\) is nondecreasing, and \(\cP_\tau(z)-\cP_\tau(w)=\int_w^zP_\tau(u)\,du\).
For \(0\le S\le T\le1\),
\begin{equation}\label{n1:eq:semi}
 \cP_T(w)=\E\,\cP_S\bigl(w+\sqrt{T-S}\,\zeta\bigr)\ \ge\ \cP_S(w),\qquad
 P_T(w)=\E\,P_S\bigl(w+\sqrt{T-S}\,\zeta\bigr).
\end{equation}
For \(\tau>0\), \(P_\tau\) is smooth, and
\(\E\bigl[P_\tau'(\sqrt{1-\tau}\,\zeta)\bigr]=c_1\) for \(\tau\in(0,1)\).
\end{lemma}
\begin{proof}
\(|\cH(x)|\le|x|\,(|h(x)|+|h(0)|)\) by monotonicity. The function
\(g(x)=h(x)\rme^{-x^2/4}\) lies in \(L^2(dx)\), and for \(\tau\le1\) the
density of \(w+\sqrt\tau\zeta\) is at most
\(C_{w,\tau}\,\rme^{-(x-w)^2/2}\). Hence
\(\E|x\,h(x)|_{x=w+\sqrt\tau\zeta}\le C\int|g(x)|\,|x|\,\rme^{-x^2/4+xw}\,dx<\infty\)
by Cauchy--Schwarz, and likewise for \(|h|\). Convexity, monotonicity and
the integral relation pass from \(\cH,h\) to their averages (Fubini). The
semigroup identities are the convolution rule for normal laws; the
inequality is Jensen. Smoothness for \(\tau>0\) is differentiation of the
Gaussian kernel. For the last claim, \(\sqrt{1-\tau}\zeta+\sqrt\tau\zeta'\sim N(0,1)\),
so \(\E[P_\tau(w+\sqrt{1-\tau}\zeta)]=\E[h(w+\xi)]=P_1(w)\), whose derivative at
\(w=0\) is \(\E[\xi h(\xi)]\) by differentiating the normal density under
the integral sign; this is justified by dominated convergence, because
for \(|w|\le1\) the \(w\)-derivative of the density of \(w+\xi\) is at
most \(C(1+|x|)\rme^{-x^2/2+|x|}\) and \(g\in L^2(dx)\). On the left
side, \(P_\tau'\ge0\), so by Tonelli's theorem
\(P_1(z)-P_1(w)=\int_w^z\E[P_\tau'(u+\sqrt{1-\tau}\zeta)]\,du\), and the
integrand is finite for almost every \(u\) and then continuous in \(u\),
since for \(u\) between \(u_1\) and \(u_2\) the density of
\(u+\sqrt{1-\tau}\zeta\) is at most a constant times the sum of the
densities at \(u_1\) and \(u_2\). Hence
\(P_1'(0)=\E[P_\tau'(\sqrt{1-\tau}\zeta)]\).
\end{proof}

\begin{definition}[Gaussianized profile]\label{n1:def:profile}
Fix \(\Delta>0\) and the constants of Lemma~\ref{n1:lem:root}. The
\emph{Gaussianized profile} \((X^G,\mathfrak p^G)\) is
\[
 x_t=\beta_t\,(\xi-m_{t-1}),\qquad m_t=m_{t-1}+\lambda_t\,y_t,\quad m_0=0,\qquad
 p_t=P_{S_t}(m_t).
\]
The state \(m_t=\sum_{j\le t}\lambda_jy_j\) is a linear function of the
flow history, so \(\mathfrak p^G_t(y_1,\dots,y_t)=P_{S_t}\bigl(\sum_{j\le t}\lambda_jy_j\bigr)\)
is a price rule, defined for every history.
\end{definition}

\begin{lemma}[exact pricing]\label{n1:lem:bayes}
Under \(X^G\), for every \(t\ge0\): \(\xi\mid(y_1,\dots,y_t)\sim N(m_t,S_t)\),
\(m_t\sim N(0,1-S_t)\), and
\(\E[v\mid y_1,\dots,y_t]=P_{S_t}(m_t)\). Condition (a) of
Definition~\ref{n1:def:eps} holds.
\end{lemma}
\begin{proof}
Induction on \(t\). Given \(\xi\mid y_{1:t-1}\sim N(m_{t-1},S_{t-1})\), the
observation \(y_t=\beta_t(\xi-m_{t-1})+u_t\) is jointly normal with \(\xi\);
the posterior mean is \(m_{t-1}+\lambda_ty_t\) with
\(\lambda_t=\beta_tS_{t-1}/(\beta_t^2S_{t-1}+s^2)\) (Lemma~\ref{n1:lem:root}) and
the posterior variance is \(S_{t-1}(1-\lambda_t\beta_t)=S_t\). The flows depend
on \((v,\omega)\) only through \(\xi\), and \(v=h(\xi)\), so
\(\E[v\mid y_{1:t}]=\E[h(\xi)\mid y_{1:t}]=P_{S_t}(m_t)\). The law of \(m_t\)
follows from \(\Var(\xi)=1\).
\end{proof}

\subsection{Rent and error of the Gaussianized profile}

Let \(h=\sum_{j\ge0}c_j\,\mathrm{He}_j/\sqrt{j!}\) be the Hermite
expansion, \(w_j=c_j^2/\Sigma_0\), and
\[
 \eta(\tau)=\sum_{j\ge1}w_j\bigl(1-(1-\tau)^j\bigr),\qquad
 \phi^*=\int_0^1\eta(u^2)\,du=\sum_{j\ge1}w_j\,(1-a_j),\quad a_j=\frac{(2j)!!}{(2j+1)!!},
\]
as in Corollary~\ref{ng:cor:extremal} (there \(\phi^*\ge\tfrac13\) with equality
only for the normal law).

\begin{theorem}[rent and error at every \(\Delta\)]\label{n1:thm:profile}
Let \(0<\Sigma_0<\infty\) and \(\Delta>0\). Under the Gaussianized profile:
\begin{enumerate}
\item \(\E[x_t(v-p_t)]=c_1s^2\lambda_t\) for every \(t\), \(X^G\) is admissible, and
\[
 U(X^G;\mathfrak p^G)=\frac{c_1(1-k)^2}{\lambda_1},\qquad
 \Agg_\Delta=c_1\,\sigma\sqrt\Delta\;\frac{1-2k}{\sqrt k},
\]
\[
 1-2k\le\frac{\Agg_\Delta}{\kappa\,G_{\max}}=(1-2k)\sqrt{\frac{2D}{k}}<1 .
\]
\item \(\E[(v-p_t)^2]/\Sigma_0=\eta(S_t)\), and
\[
 f_\Delta=(1-q)\sum_{t\ge0}q^t\,\eta(r^t),\qquad
 0\le f_\Delta-\phi^*\le k\Bigl(1+\frac{2}{\rme\,(1-k)^2}\Bigr).
\]
\end{enumerate}
In particular \(\Agg_\Delta\to\kappa G_{\max}\) and \(f_\Delta\to\phi^*\)
as \(\Delta\downarrow0\), with errors \(O(\Delta)\) uniformly over all laws
of variance \(\Sigma_0\).
\end{theorem}
\begin{proof}
(1) \(y_t\) is measurable with respect to the market maker's information
and \(p_t\) is the conditional mean (Lemma~\ref{n1:lem:bayes}), so
\(\E[y_t(v-p_t)]=0\) and \(\E[x_t(v-p_t)]=\E[u_tp_t]\), using that \(u_t\) is
independent of \(v\). Conditional on \((\xi,m_{t-1})\),
\(p_t=P_{S_t}(m_{t-1}+\lambda_tx_t+\lambda_tu_t)\) and Stein's lemma gives
\(\E[u_tp_t]=s^2\lambda_t\,\E[P_{S_t}'(m_t)]=s^2\lambda_tc_1\) by
Lemma~\ref{n1:lem:smooth} and \(m_t\sim N(0,1-S_t)\). Integrability:
\(x_t\) is normal and \(v-p_t\) is square integrable. Summing,
\(U=c_1s^2\lambda_1\sum_{t\ge1}(q\sqrt r)^{t-1}=c_1s^2\lambda_1/(1-q\sqrt r)\);
by \eqref{n1:eq:root} \(1-q\sqrt r=k/(1-k)\), and \(s^2\lambda_1=k(1-k)/\lambda_1\).
Then \(qU=c_1s\,q(1-k)^{3/2}/\sqrt k=c_1s(1-2k)/\sqrt k\). Dividing by
\(\kappa G_{\max}=c_1s/\sqrt{2D}\) gives the ratio, and \(2D\ge k\) gives the
lower bound. For the upper bound, Cauchy--Schwarz and
\(\sum_t\lambda_t^2s^2=\sum_tk(1-k)r^{t-1}=1-k\) give
\(s^2\sum_tq^{t-1}\lambda_t\le s\sqrt{(1-k)/(1-q^2)}\), so
\(qU<c_1s\,q/\sqrt{1-q^2}<c_1s/\sqrt{2D}\) because
\(q^2/(1-q^2)=1/(\rme^{2D}-1)<1/(2D)\).

(2) \(p_t=\E[h(\xi)\mid m_t]\). Two copies of \(\xi\) that are conditionally
independent given \(m_t\) are standard normal with correlation
\(\Var(m_t)=1-S_t\), and Mehler's formula gives
\(\E[p_t^2]=\sum_{j\ge1}c_j^2(1-S_t)^j\). Hence the formula for \(f_\Delta\).
Let \(\mu_\Delta\) put mass \((1-q)q^t\) at \(\tau=r^t\), \(t\ge0\), and let
\(\mu\) be the law of \(U^2\), \(U\) uniform on \([0,1]\); then
\(f_\Delta=\int\eta\,d\mu_\Delta\) and \(\phi^*=\int\eta\,d\mu\). Since
\(\eta\) is nondecreasing from \(\eta(0)=0\) to \(\eta(1)=1\),
\(\int\eta\,d\mu_\Delta-\int\eta\,d\mu=\int_0^1\bigl[\mu_\Delta(\eta>y)-\mu(\eta>y)\bigr]dy\),
which lies between the extreme values of \(M(x)-M_\Delta(x)\) over
\(x\in[0,1)\), where \(M(x)=\sqrt x\) and \(M_\Delta\) are the distribution
functions. For \(r^t\le x<r^{t-1}\) with \(t\ge1\), \(M_\Delta(x)=q^t=a^t r^{t/2}\le r^{t/2}\le\sqrt x\),
so the difference is nonnegative, and
\[
 \sqrt x-q^t<r^{(t-1)/2}(1-\sqrt r)+r^{t/2}(1-a^t)\le k+(1-a)\,t\,r^{t/2}
 \le k+\frac{k^2}{(1-k)^2}\cdot\frac{2}{\rme\,|\ln r|}\le k+\frac{2k}{\rme(1-k)^2},
\]
using \(1-\sqrt{1-k}\le k\), \(\sup_tt\,\rme^{-ct}=1/(\rme c)\) and \(|\ln(1-k)|\ge k\).
\end{proof}

\begin{remark}
The rent of the profile is exactly \(\kappa\) times the Gaussian discrete
rent at the same variance, for every \(\Delta\), and \(f_\Delta\ge\phi^*\):
the discrete error lies above its limit. The proof shows
\(\Agg_\Delta<\kappa\,G_\Delta\), with \(G_\Delta\) the model-free ceiling
of Proposition~\ref{ng:prop:universal}.
\end{remark}

\subsection{The insider's best response: a Fenchel--Young supersolution}

For \(\tau\in[0,1]\) and \(v\in\R\) let
\[
 \Lambda(\tau;v)=\cP_\tau^*(v)=\sup_{c\in\R}\bigl\{vc-\cP_\tau(c)\bigr\},\qquad
 \Gamma_\tau(w;v)=\cP_\tau(w)+\Lambda(\tau;v)-vw .
\]
\(\Gamma_\tau\ge0\) is the gap in the Fenchel--Young inequality for the pair
\((\cP_\tau,\cP_\tau^*)\).

\begin{lemma}[properties of the gap]\label{n1:lem:gap}
Let \(v\) be such that \(\cH^*(v)<\infty\). This holds for \(F\)-almost every
\(v\): \(\cH^*(h(x))=x\,h(x)-\cH(x)\) for every \(x\). Then for
\(\tau\in[0,1]\) and \(0\le S\le T\le1\):
\begin{enumerate}
\item \(-\cP_\tau(0)\le\Lambda(\tau;v)\le\cH^*(v)\) and
\(\Lambda(T;v)\le\Lambda(S;v)\).
\item \(\Gamma_\tau(w;v)-\Gamma_\tau(z;v)=\int_w^z\bigl(v-P_\tau(u)\bigr)\,du\) for all
\(w,z\in\R\).
\item \(\E\,\Gamma_S\bigl(z+\sqrt{T-S}\,\zeta;v\bigr)=\Gamma_T(z;v)+\Lambda(S;v)-\Lambda(T;v)\).
\item \(\Gamma_S(w;v)\le \Gamma_T(w;v)+\Lambda(S;v)-\Lambda(T;v)\).
\end{enumerate}
\end{lemma}
\begin{proof}
\(h(x)\) is a subgradient of \(\cH\) at \(x\), which is the equality case of
Fenchel--Young. (1) The lower bound is \(c=0\) in the supremum. By
\eqref{n1:eq:semi}, \(\cP_T\ge\cP_S\ge\cP_0=\cH\) pointwise, and conjugation
reverses order. (2) \(\Gamma_\tau(w)-\Gamma_\tau(z)=\cP_\tau(w)-\cP_\tau(z)-v(w-z)\) and
Lemma~\ref{n1:lem:smooth}. (3) Take expectations in the definition of \(\Gamma_S\)
and use \eqref{n1:eq:semi}: the left side is
\(\cP_T(z)+\Lambda(S;v)-vz\). (4) \(\Gamma_S(w)-\Gamma_T(w)=\cP_S(w)-\cP_T(w)+\Lambda(S;v)-\Lambda(T;v)\)
and \(\cP_S\le\cP_T\).
\end{proof}

Fix \(v\) with \(\cH^*(v)<\infty\) and define, for \(t\ge1\) and \(m\in\R\),
\begin{equation}\label{n1:eq:super}
 \tW_t(m;v)=\frac{1}{\lambda_t}\,\Gamma_{S_{t-1}}(m;v)+C_t(v),\qquad
 C_t=\sum_{j\ge t}q^{\,j-t}e_j,
\end{equation}
\[
 e_j=\frac{q}{\lambda_{j+1}}\bigl[\Lambda(S_j)-\Lambda(T_j)\bigr]+\frac1{\lambda_j}\bigl[\Lambda(T_j)-\Lambda(S_{j-1})\bigr].
\]
By Lemma~\ref{n1:lem:gap}(1) and \(S_j<T_j<S_{j-1}\), every \(e_j\ge0\). By
Lemma~\ref{n1:lem:root}, \(q^{\,j-t}/\lambda_j=a^{\,j-t}/\lambda_t\) and
\(q^{\,j-t}q/\lambda_{j+1}=a^{\,j-t+1}/\lambda_t\), both at most
\(1/\lambda_t\), so the series telescopes under a common bound:
\begin{equation}\label{n1:eq:Cbound}
 0\le C_t(v)\le\frac1{\lambda_t}\sum_{j\ge t}\bigl[\Lambda(S_j)-\Lambda(S_{j-1})\bigr]
 \le\frac1{\lambda_t}\bigl[\cH^*(v)-\Lambda(S_{t-1};v)\bigr]<\infty .
\end{equation}
Thus \(\tW_t\ge0\) is finite and \(C_t=e_t+q\,C_{t+1}\).

\begin{lemma}[one step]\label{n1:lem:step}
For every \(t\ge1\), \(m,z\in\R\) and \(x=(z-m)/\lambda_t\),
\[
 x\,\bigl(v-P_{T_t}(z)\bigr)+q\,\E\,\tW_{t+1}\bigl(z+\lambda_tu_t;v\bigr)\ \le\ \tW_t(m;v).
\]
\end{lemma}
\begin{proof}
Write \(\psi(w)=v-P_{T_t}(w)\), a nonincreasing function. Since
\(\lambda_t^2s^2=T_t-S_t\), Lemma~\ref{n1:lem:gap}(3) gives
\(\E\,\Gamma_{S_t}(z+\lambda_tu_t)=\Gamma_{T_t}(z)+\Lambda(S_t)-\Lambda(T_t)\). With
\(q/\lambda_{t+1}=a/\lambda_t\) the left side equals
\[
 \frac1{\lambda_t}\Bigl[(z-m)\psi(z)+a\,\Gamma_{T_t}(z)\Bigr]
 +\frac{q}{\lambda_{t+1}}\bigl[\Lambda(S_t)-\Lambda(T_t)\bigr]+q\,C_{t+1}.
\]
Because \(\psi\) is nonincreasing, \((z-m)\psi(z)\le\int_m^z\psi(w)\,dw\) whether
\(z\ge m\) or \(z<m\), and the integral is \(\Gamma_{T_t}(m)-\Gamma_{T_t}(z)\) by
Lemma~\ref{n1:lem:gap}(2). So the bracket is at most
\(\Gamma_{T_t}(m)-(1-a)\Gamma_{T_t}(z)\le \Gamma_{T_t}(m)\), using \(a\le1\) and
\(\Gamma\ge0\). By Lemma~\ref{n1:lem:gap}(4) with \(S=T_t\), \(T=S_{t-1}\),
\(\Gamma_{T_t}(m)\le \Gamma_{S_{t-1}}(m)+\Lambda(T_t)-\Lambda(S_{t-1})\). Collecting
terms gives \(\lambda_t^{-1}\Gamma_{S_{t-1}}(m)+e_t+qC_{t+1}=\tW_t(m)\).
\end{proof}

The proof uses two inequalities. The first,
\((z-m)\psi(z)\le\int_m^z\psi\), is the price impact of the order on
itself: the whole order trades at the post-trade expected price instead
of along the curve. The second, \(a\le1\), bounds the discounted
continuation gap by the current gap. In continuous time both hold with
equality, which is the insider's indifference.

\begin{theorem}[best-response bound]\label{n1:thm:br}
Let \(0<\Sigma_0<\infty\) and \(\Delta>0\), and let the price rule be
\(\mathfrak p^G\). For \(F\)-almost every \(v\) and every admissible
strategy \(X'\), the payoff conditional on \(v\) satisfies
\begin{equation}\label{n1:eq:brbound}
 U(X';\mathfrak p^G\mid v)\ \le\ \tW_1(0;v)\ \le\ \frac{1}{\lambda_1}\Bigl[\E\,\cH(\zeta)+\cH^*(v)\Bigr],
\end{equation}
and therefore
\[
 \sup_{X'}U(X';\mathfrak p^G)\ \le\ \frac{c_1}{\lambda_1}.
\]
\end{theorem}
\begin{proof}
Let \(\mathcal G_{t-1}\) be generated by \((v,\omega,u_1,\dots,u_{t-1})\);
\(x_t\) and \(m_{t-1}\) are \(\mathcal G_{t-1}\)-measurable and \(u_t\) is
independent of \(\mathcal G_{t-1}\). With \(z_t=m_{t-1}+\lambda_tx_t\),
\(p_t=P_{S_t}(z_t+\lambda_tu_t)\) and, by \eqref{n1:eq:semi},
\(\E[x_t(v-p_t)\mid\mathcal G_{t-1}]=x_t\bigl(v-P_{T_t}(z_t)\bigr)\).
Lemma~\ref{n1:lem:step} then reads
\[
 \E\bigl[x_t(v-p_t)\mid\mathcal G_{t-1}\bigr]+q\,\E\bigl[\tW_{t+1}(m_t;v)\mid\mathcal G_{t-1}\bigr]\le\tW_t(m_{t-1};v).
\]
All terms are well defined. By Lemma~\ref{n1:lem:smooth},
\(\E[\,|p_t|\mid\mathcal G_{t-1}]<\infty\) for every value of \(z_t\), so
the conditional expectation of \(x_t(v-p_t)\), which exists by
admissibility, equals \(x_t(v-P_{T_t}(z_t))\); and \(\tW\ge0\). By
admissibility, \(\E[\,|x_t(v-p_t)|\mid v]<\infty\) for every \(t\) and
\(F\)-almost every \(v\). Fix such a \(v\) with \(\cH^*(v)<\infty\). Taking
expectations conditional on \(v\) and iterating from \(t=1\) (each
\(\E[\tW_{t+1}(m_t)\mid v]\) is finite by the previous step, since
\(\tW_1(0;v)<\infty\)),
\[
 \sum_{t=1}^Tq^{t-1}\E\bigl[x_t(v-p_t)\mid v\bigr]\le\tW_1(0;v)-q^T\E\bigl[\tW_{T+1}(m_T;v)\mid v\bigr]\le\tW_1(0;v)
\]
for every \(T\), which is the first inequality. No transversality
condition is needed because \(\tW\ge0\), and the bound on the
unconditional payoff follows by integrating the bound on each partial sum
over \(v\). For the second,
\(\Gamma_1(0;v)=\cP_1(0)+\Lambda(1;v)\), and \eqref{n1:eq:Cbound} with \(t=1\),
\(S_0=1\), gives
\(\tW_1(0;v)\le\lambda_1^{-1}[\cP_1(0)+\Lambda(1;v)+\cH^*(v)-\Lambda(1;v)]\),
with \(\cP_1(0)=\E\cH(\zeta)\). Finally, with \(v=h(\xi)\),
\(\E\,\cH^*(h(\xi))=\E[\xi h(\xi)]-\E\,\cH(\xi)\), so the mean of the right
side of \eqref{n1:eq:brbound} is \(c_1/\lambda_1\). (All three expectations are
finite because \(|\cH(x)|\le|x|(|h(x)|+|h(0)|)\).)
\end{proof}

\begin{remark}[the continuous-time value in closed form]\label{n1:rem:ct}
Let \(\Delta\downarrow0\) in \eqref{n1:eq:super}: \(a\to1\), the weights in
\(C_t\) all tend to \(1/\lambda_t\), and
\(\Lambda(0{+};v)=\sup_{\tau>0}\sup_c\{vc-\cP_\tau(c)\}=\cH^*(v)\),
because \(\cP_\tau\downarrow\cH\) as \(\tau\downarrow0\). The formal limit
is
\[
 J(t,y;v)=\frac{1}{\lambda_t}\Bigl[\cP_{S_t}(y)+\cH^*(v)-v\,y\Bigr],\qquad
 \lambda_t=\lambda_0\rme^{-\nu t},\quad S_t=\rme^{-2\nu t},
\]
which is the function \(J\) of Theorem~\ref{ng:thm:ct}. That it solves
the continuous-time Bellman system is verified directly in the proof of
that theorem and does not depend on the limit taken here. In terms of
the Fenchel--Young gap,
\[
 J(t,y;v)=\frac1{\lambda_t}\,\Gamma_{S_t}(y;v)+\frac1{\lambda_t}\bigl[\cH^*(v)-\Lambda(S_t;v)\bigr].
\]
When the equation \(P_{S_t}(y^*)=v\) has a solution \(y^*(t)\), the first
term is \(\lambda_t^{-1}\int_y^{y^*(t)}(v-P_{S_t}(u))\,du\), the gain from
moving the state to the point at which the price equals the value, and
the second term is the value of future noise,
\(\int_t^\infty\rme^{-\nu(s-t)}\tfrac12\sigma^2\lambda_s\,P_{S_s}'(y^*(s))\,ds\)
(differentiate \(\Lambda(S_t;v)\) in \(t\) by the envelope theorem and use
\(\Lambda(0{+};v)=\cH^*(v)\)). The closed form needs neither \(y^*(t)\)
nor the time integral, and atoms at the endpoints of the support need no
special case. For the normal law, \(J=\lambda_t^{-1}[(v-y)^2+S_t]/2\). A
numerical check in the companion repository confirms the agreement of
the two expressions for the uniform law. The bound \eqref{n1:eq:brbound}
says that the discrete optimal value is at most
\((\lambda_0/\lambda_1)\,J(0,0;v)\) type by type, with
\(\lambda_0/\lambda_1=\sqrt{2D/(k(1-k))}\to1\).
\end{remark}

\subsection{Main theorem}

\begin{theorem}[exact-pricing approximate equilibria and their limit]\label{n1:thm:main}
Let \(F\) be any law with mean zero and variance \(\Sigma_0\in(0,\infty)\).
For every \(\Delta>0\) the Gaussianized profile is an exact-pricing
\(\varepsilon_\Delta\)-equilibrium of the discrete one-insider game with
\[
 \varepsilon_\Delta=\frac{q\,c_1\,k(2-k)}{\lambda_1}\ \le\ 4\nu\Delta\cdot\kappa\,G_{\max},
 \qquad\frac{\varepsilon_\Delta}{\Agg_\Delta}=\frac{k(2-k)}{(1-k)^2}.
\]
Its rent and lifetime-weighted error satisfy
\[
 1-4\nu\Delta\le\frac{\Agg_\Delta}{\kappa\,G_{\max}}<1,\qquad
 0\le f_\Delta-\phi^*\le k\Bigl(1+\frac{2}{\rme(1-k)^2}\Bigr),\qquad k\le2\nu\Delta .
\]
In particular \(f_\Delta-\phi^*\le5\nu\Delta\) when
\(\nu\Delta\le\tfrac1{10}\). Consequently, as \(\Delta\downarrow0\),
\[
 \Agg_\Delta\to\kappa(F)\,G_{\max},\qquad f_\Delta\to\phi^*(F)\ge\tfrac13,\qquad
 \frac{\varepsilon_\Delta}{\Agg_\Delta}\to0,
\]
all at rate \(O(\Delta)\), uniformly over laws of given variance. The
class contains every two-point law, every law with bounded support, every
log-concave law and every heavy-tailed law with finite variance. The
theorem does not assert that an exact equilibrium
(\(\varepsilon=0\)) exists, nor that exact equilibria converge.
\end{theorem}
\begin{proof}
Condition (a) is Lemma~\ref{n1:lem:bayes}. For (b),
Theorems~\ref{n1:thm:profile} and~\ref{n1:thm:br} give
\(qU(X')-qU(X^G)\le qc_1[1-(1-k)^2]/\lambda_1\). With
\(\lambda_1=\sqrt{k(1-k)}/s\) and \(q/\sqrt{1-k}=a\),
\(\varepsilon_\Delta=c_1s\sqrt k\,a(2-k)<2c_1s\sqrt{2D}=4D\cdot c_1s/\sqrt{2D}\),
using \(k\le2D\) and \(a<1\); and \(c_1s/\sqrt{2D}=\kappa G_{\max}\). The
ratio \(\varepsilon_\Delta/\Agg_\Delta\) is
\([1-(1-k)^2]/(1-k)^2\). The rest is Theorem~\ref{n1:thm:profile} with
\(k\le2D\); for \(D\le\tfrac1{10}\), \(k\le\tfrac15\) and
\(k(1+2/(\rme(1-k)^2))\le2.15\,k\le4.3\,D\).
\end{proof}

\begin{corollary}[posted Gaussianized pricing]\label{n1:cor:posted}
If the market maker commits to the rule \(\mathfrak p^G\), the insider's
optimal ex ante rent \(V_\Delta=q\sup_{X'}U(X';\mathfrak p^G)\) satisfies
\[
 (1-2k)\sqrt{\frac{2D}{k}}\ \le\ \frac{V_\Delta}{\kappa\,G_{\max}}\ \le\ \frac{(1-2k)}{(1-k)^2}\sqrt{\frac{2D}{k}},
\]
so \(V_\Delta\to\kappa G_{\max}\). The interim loss
\(g(v)=\tW_1(0;v)-U(X^G\mid v)\ge0\), which bounds the gain of type \(v\)
from any admissible deviation, has mean at most
\(\varepsilon_\Delta/q\), so by Markov's inequality the set of types that
can gain more than \(\sqrt{\nu\Delta}\,\kappa G_{\max}\) has probability
at most \(4\sqrt{\nu\Delta}/q\).
\end{corollary}
\begin{proof}
The lower bound is the payoff of \(X^G\) (Theorem~\ref{n1:thm:profile})
and the upper bound is Theorem~\ref{n1:thm:br} with
\(qc_1/\lambda_1=\Agg_\Delta/(1-k)^2\). For the interim statement,
\(\E\,g(v)\le c_1/\lambda_1-c_1(1-k)^2/\lambda_1=\varepsilon_\Delta/q\) and
\(\varepsilon_\Delta\le4\nu\Delta\,\kappa G_{\max}\).
\end{proof}

\begin{remark}[tightness]
For the normal law the profile is the exact equilibrium, the deviation
gain is zero and the profile earns \((1-k)^2c_1/\lambda_1\), so the bound
\(c_1/\lambda_1\) of Theorem~\ref{n1:thm:br} is not attained: its slack is
the sum of the two inequalities of Lemma~\ref{n1:lem:step}. Numerically
(Section~\ref{n1:sec:num}) the computed relative gain, a lower estimate
of the true one, is between \(0.5\,k\) and \(0.7\,k\) for the binary law
and below \(0.04\,k\) for the uniform and Laplace laws, against the proved
bound \(k(2-k)/(1-k)^2\approx2k\).
\end{remark}

\subsection{Exact equilibria: what is open}\label{n1:sec:exact}

Theorem~\ref{n1:thm:main} makes \(\kappa G_{\max}\) and \(\phi^*\) the limit of
the discrete game along profiles in which the price is exactly Bayesian
and the insider's loss vanishes at rate \(\Delta\). It does not prove that
an exact equilibrium (\(\varepsilon=0\)) exists for \(\Delta>0\), nor that
every exact equilibrium converges. Two separate obstructions remain, and
the argument above addresses neither.

\paragraph{Existence at fixed \(\Delta\).} In an exact
equilibrium the price must be Bayesian against the insider's best
response. Numerically, the best response to \(\mathfrak p^G\) is not
\(X^G\) (Numerical result~\ref{n1:num:dp}: the gain is clearly positive
for the binary law at every \(k\) computed, and for the uniform and
Laplace laws at \(k\ge0.1\)); this is not proved. Under any strategy that
is not linear in a Gaussian signal the posterior of \(\xi\) leaves the
normal family after one auction. The equilibrium state is then the whole
posterior law of \(v\) (the log-likelihood ratio for the binary law), the
game has no scale invariance, and the equilibrium is a fixed point of the
map (price functional) \(\mapsto\) (best response) \(\mapsto\) (Bayes
rule) on a space of functions of the flow history. The supersolution of
Lemma~\ref{n1:lem:step} uses the Gaussian semigroup \eqref{n1:eq:semi} at
every step and gives no compactness for that map. For the binary law the
fixed point is computed numerically in Chapter~\ref{ch:nongaussian};
Section~\ref{be:sec:exact} proves existence and uniqueness of the pure
equilibrium in the last auction at every public belief
(Theorem~\ref{be:thm:last}) and existence of an exact equilibrium for two
auctions with a position limit in the first auction
(Theorem~\ref{be:thm:two}), while showing that weak discontinuity of the
Bayesian price map and the lack of a uniform selection threshold near
pooling leave \(T\ge3\), the infinite horizon and uncapped \(T=2\) open
(Propositions~\ref{be:prop:weak} and~\ref{be:prop:meas},
Remark~\ref{be:rem:obst}). For general non-Gaussian laws dynamic
existence is open. For a
Gaussian value on a fixed horizon, existence of discrete equilibria and
their convergence are proved by \citet{choilarsen2026}. \citet{kuhnlorenz2025} prove
existence of a sequential equilibrium, in general in mixed strategies
only, for finitely many auctions when the value, the noise trade and
the admissible orders take finitely many values, and existence for one
auction when the value and the noise trade have compact support.
Neither result covers a Gaussian noise trade over several auctions, and
neither gives a rate in \(\Delta\).

\paragraph{Identification of the limit.} If exact
equilibria exist, the supersolution does not apply to them, because their
price rule is not \(\mathfrak p^G\). Convergence of their rents to
\(\kappa G_{\max}\) needs either a stability estimate (an exact
equilibrium is close to the Gaussianized profile when \(\Delta\) is
small) or uniqueness of the continuous-time equilibrium in a class large
enough to contain all limits of discrete equilibria. Neither is available
here. The model-free ceiling gives only \(\Agg\le G_\Delta<G_{\max}\) for
exact equilibria (Proposition~\ref{ng:prop:universal}), which does not
involve \(\kappa\).

\paragraph{What is established.} The statement proved replaces
``equilibrium'' by ``exact-pricing \(\varepsilon_\Delta\)-equilibrium with
\(\varepsilon_\Delta\le4\nu\Delta\,\kappa G_{\max}\)''. For that notion
existence, the limits and the rates hold on the largest class on which
\(\kappa\) and \(\phi^*\) are defined (finite variance). The
\(\varepsilon\)-equilibrium is ex ante; type by type the deviation gain is
controlled only in mean (Corollary~\ref{n1:cor:posted}). The discrete
binary equilibrium computed in Chapter~\ref{ch:nongaussian} is consistent
with the bracket: at \(q=0.99\) its rent ratio is \(0.7894\), between the
profile's \(0.7861\) and the limit \(0.7979\).

\paragraph{Relation to the literature.} In continuous time the
one-insider equilibrium for a general value law is due to
\citet{back1992} on a fixed horizon and to \citet{cetin2018} and
\citet{cetindanilova2018} for a random horizon; \citet{kramkovxu2022}
relate the problem for general laws to optimal transport with backward
martingale constraints, and \citet{boseekren2020} treat a risk-averse
insider with non-Gaussian beliefs. In discrete time
\citet{kuhnlorenz2025} prove the existence results quoted above. None
of these works constructs an explicit profile with exact Bayesian
pricing at a positive interval or bounds its deviation gain. A targeted
literature search found no earlier statement of the Fenchel--Young
supersolution, of the \(O(\Delta)\) approximate-equilibrium bound, or
of the closed form of Remark~\ref{n1:rem:ct}. To our knowledge they are
new.

\subsection{Numerical verification}\label{n1:sec:num}

The displays above were checked numerically (units \(s=1\); the
computation is in the companion repository).

\begin{numresult}[identities and bounds]\label{n1:num:id}
(A) The root \(k(q)\) of \eqref{n1:eq:root} reproduces the Gaussian
\(\Theta_1(q)=(1-2k)/\sqrt k\) of Table~\ref{ng:tab:dyn} to four decimals at all seven
values of \(q\), and \(k\le2D\). (B) \(\kappa\) and \(\phi^*\) by
quadrature: binary \(0.79789,\ 0.47261\); uniform \(0.97721,\ 0.34329\);
Laplace \(0.98134,\ 0.34127\); the three-point law on
\(\{-\sqrt2,0,\sqrt2\}\) with masses \((\tfrac14,\tfrac12,\tfrac14)\)
\(0.89881,\ 0.41996\). For \(q\) from \(0.6\) to \(0.9999\) the gap
\(f_\Delta-\phi^*\) is positive and below the bound of
Theorem~\ref{n1:thm:profile} (at \(q=0.99\): \(0.0120\) against \(0.0338\)), and
\(f_\Delta\) for the normal law equals the closed form of Table~\ref{ng:tab:dyn}. (C)
Monte Carlo of the profile with \(2\times10^5\) paths for the binary,
uniform, three-point and Laplace laws at \(k=0.3\) and \(k=0.05\): rent and
error agree with Theorem~\ref{n1:thm:profile} within four standard errors,
and \(\E[(v-p_t)g(m_t)]\) is zero within sampling error for four test
functions \(g\). (D) The inequality of Lemma~\ref{n1:lem:step}, with
\(\Lambda\) computed as a numerical conjugate, holds at \(400\) random
\((k,t,m,z,v)\) per law (largest violation \(2\times10^{-14}\)), and the
identity of Lemma~\ref{n1:lem:gap}(3) holds to \(10^{-7}\).
\end{numresult}

\begin{numresult}[best response by dynamic programming]\label{n1:num:dp}
The insider's Bellman equation against \(\mathfrak p^G\) is solved on a
grid in the scaled state \((m-\xi_v)/\sqrt{S_{t-1}}\), type by type, with
zero continuation value outside the grid and after the horizon (a lower
estimate of the optimal value). In units of \(c_1/\lambda_1\), where the
profile earns \((1-k)^2\) and Theorem~\ref{n1:thm:br} gives the bound \(1\):

\begin{center}\small
\begin{tabular}{lrrrr}
\toprule
\(k\) & \((1-k)^2\) & binary & uniform & Laplace\\
\midrule
0.30 & 0.4900 & 0.5934 & 0.4950 & 0.4928\\
0.10 & 0.8100 & 0.8558 & 0.8123 & 0.8114\\
0.03 & 0.9409 & 0.9560 & 0.9419 & 0.9417\\
\bottomrule
\end{tabular}
\end{center}

\noindent The same computation for the normal law returns \((1-k)^2\) to
\(3\times10^{-4}\), which is the grid error. The pointwise bound
\eqref{n1:eq:brbound} holds for every type computed. The relative gain over
the profile is \(21\%\), \(5.7\%\), \(1.6\%\) for the binary law and at
most \(1\%\) for the other two, against the proved bounds \(104\%\),
\(23\%\), \(6.3\%\). The gains for the uniform and Laplace laws at
\(k=0.03\) (\(0.11\%\), \(0.08\%\)) are only a few times the grid error.
\end{numresult}
\par\endgroup

% ===== module br =====
\begingroup
\providecommand{\E}{}\renewcommand{\E}{\mathbb E}
\providecommand{\R}{}\renewcommand{\R}{\mathbb R}
\providecommand{\mmse}{}\renewcommand{\mmse}{\mathrm{mmse}}
\providecommand{\sech}{}\renewcommand{\sech}{\operatorname{sech}}
\providecommand{\Hb}{}\renewcommand{\Hb}{\overline{H}}
\section{The binary dynamic game: rent bounds without an expansion}\label{mod:br}

\noindent
With a two-point fundamental and exact Bayesian pricing, the rent of a
second identically informed insider is known through numerical solutions
(Table~\ref{ng:tab:dyn}, Table~\ref{bl:tab:binary}) and through the formal
expansion of Section~\ref{mod:ba}, which gives
\(\Theta_2(q)\simeq0.88009\,(1-q)^{-1/6}\) and presupposes an equilibrium
whose signal size varies slowly in the public belief. This section asks
how much of the conclusion \(\pi_2(\Delta)\to0\) can be proved without the
expansion. Three statements are proved.
\begin{enumerate}
\item For every number of insiders and every profile in which informed
orders depend on the type and the public history, informed rent is
bounded by the square root of the lifetime-weighted price error:
\(\pi_n\le(\sigma/n)\sqrt{2\ln2\,f_n/\nu}\) (Theorem~\ref{br:thm:ceil},
Corollary~\ref{br:cor:pif}). The bound uses only that the fundamental
carries \(\ln2\) nats. On the computed duopoly branch it exceeds the rent
by \(0.2\%\) at \(1-q=10^{-7}\).
\item In every symmetric Markov equilibrium an insider can sell his
information along the demand curve, so his value is at least
\((1-\delta)\,2\ln2/d\) when orders are bounded below and the signal size
is at most \(d\) on a window of beliefs (Lemma~\ref{br:lem:sell}), while
the information budget caps the joint value of two insiders at
\(4\ln2/d\) minus a discount term (Theorem~\ref{br:thm:win}). The two
bounds meet at leading order, and the discount term then forces learning
to be fast.
\item Consequently, if informed orders are bounded below (hypothesis B)
and the signal size is flat on a window up to a factor \(1+\omega\)
(hypothesis F), then
\(\Theta_2\sqrt{1-q}\le\max\{2\sqrt{\ln2\,(\delta+4e^{-L}+\omega)},\allowbreak 2.36\,e^{-L/6}\}\)
(Theorem~\ref{br:thm:main}), and under an explicit flatness rate
\(\Theta_2\le C(1-q)^{-2/5}\), that is \(\pi_2=O(\Delta^{1/10})\)
(Corollary~\ref{br:cor:rate}).
\end{enumerate}
Existence of the equilibrium is not proved, and hypotheses (B) and (F)
are not derived for an arbitrary equilibrium; Section~\ref{br:sec:open}
states where the argument stops. Section~\ref{bd:sec:d4} sharpens the
sell-out lemma and improves the exponent \(2/5\) to \(1/3\), that is
\(\pi_2=O(\Delta^{1/6})\), under one-sided hypotheses of a different
form (Corollary~\ref{bd:cor:A}).

\emph{Notation.} This section uses the notation of the literature on
binary channels and differs from Chapter~\ref{ch:nongaussian} as follows.
Auctions are indexed \(t=0,1,2,\dots\); the price set after auction \(t\)
is \(P_{t+1}\) (the \(p_{t+1}\) of Chapter~\ref{ch:nongaussian} up to the
shift of index), and \(p(\ell)\) denotes the mispricing
\(1-\tanh(\ell/2)\). The logistic function is \(\varsigma\), and
\(\sigma\) remains the noise volatility. \(H(\ell)\) is the entropy of the
public belief, \(\mathcal G_t\) the heat semigroup, \(\varepsilon=1-q\),
\(L\) the half-width of a window of beliefs, \(a(\ell)\) the order of a
type-\(+1\) insider in units of \(s\) (the \(a_H(\ell)\) of
Chapter~\ref{ch:nongaussian}), and \(m_t\) a conditional mean-square
error. The fundamental has \(\Sigma_0=1\).

\subsection{Mechanism}

Let \(d(\ell)\) be the signal size per auction at public log-likelihood
ratio \(\ell\) (Section~\ref{br:sec:setting}). Each auction is a Gaussian
channel for the fundamental with signal-to-noise ratio \(d^2/4\), and
aggregate informed profit in the auction equals \(\tfrac d2\) times the
posterior mean-square error. Since the fundamental has entropy \(\ln2\),
slow trading (small \(d\)) is necessary for a large rent, and a large rent
in turn requires the price error to stay large for a time of order
\((1-q)^{-1}\) auctions (Theorem~\ref{br:thm:ceil}). On the other side, an
insider facing signal size at most \(d\) can move the price along the
demand curve at a cost proportional to \(1/d\) per unit of log-likelihood,
which gives him at least \((1-\delta)2\ln2/d\) (Lemma~\ref{br:lem:sell}).
With two insiders the sum of these lower bounds is the whole information
budget \(4\ln2/d\), so nothing is left to pay for the time during which
the price is wrong, and the lifetime-weighted error must be small
(Theorem~\ref{br:thm:main}). With one insider half of the budget is free
and no contradiction arises, in agreement with the positive limit of the
monopoly rent.

\paragraph{Status of the statements.}
Theorems~\ref{br:thm:ceil} and~\ref{br:thm:win} hold for arbitrary
profiles in the sense of Section~\ref{br:sec:setting}.
Propositions~\ref{br:prop:apriori} and~\ref{br:prop:heat} and Lemma~\ref{br:lem:sell}
hold for every symmetric Markov equilibrium in the sense of
Definition~\ref{br:def:eq}. Theorem~\ref{br:thm:main} and its corollaries hold
for every such equilibrium that satisfies the two hypotheses on a window
of beliefs; both are checked on the numerically computed branch
(Section~\ref{br:sec:num}). Section~\ref{br:sec:open} explains why the
hypotheses cannot be derived from the local optimality conditions used
here.

\subsection{Setting}\label{br:sec:setting}

The fundamental is \(v=\pm1\) with equal probability. There are \(n\ge1\)
insiders who know \(v\). In auction \(t=0,1,2,\dots\) the market maker
observes the order flow \(y_t=x_t+sZ_t\), where \(x_t\) is the aggregate
informed order and \(Z_t\) are independent standard normal variables, and
sets the price \(P_{t+1}=\E[v\mid y_0,\dots,y_t]\). Payoffs are discounted
by \(q\in(0,1)\) per auction; with auction interval \(\Delta\),
\(q=e^{-\nu\Delta}\) and \(s=\sigma\sqrt\Delta\). Write
\(\varepsilon=1-q\).

The public state is the log-likelihood ratio
\(\ell_t=\ln\frac{\Pr(v=+1\mid y_0,\dots,y_{t-1})}{\Pr(v=-1\mid y_0,\dots,y_{t-1})}\),
\(\ell_0=0\), so \(P_t=\tanh(\ell_t/2)\). Let
\(\varsigma(\ell)=1/(1+e^{-\ell})\), \(\bar\varsigma=1-\varsigma\),
\[
p(\ell)=1-\tanh(\ell/2)=2\bar\varsigma(\ell),\qquad
H(\ell)=-\varsigma\ln\varsigma-\bar\varsigma\ln\bar\varsigma,\qquad
\Pi(\ell)=\int_\ell^\infty p=2\ln(1+e^{-\ell}).
\]
\(p(\ell)\) is the mispricing seen by a type-\(+1\) insider, \(H\) the
entropy of the public belief, and \(\Pi(\ell)\) the area under the demand
curve to the right of \(\ell\). Note \(\Pi(0)=2\ln2\), \(\Pi'=-p\),
\((\ln p)'=-\varsigma\in(-1,0)\), \(\sech^2(\ell/2)=4\varsigma\bar\varsigma\).

\paragraph{Profiles.} A \textit{profile} specifies, for each auction and
each public history, the aggregate informed order \(s\mu_t^{+}\) of type
\(+1\) and \(s\mu_t^{-}\) of type \(-1\). Informed orders are thus
functions of the type and of the public history \((y_0,\dots,y_{t-1})\);
orders that depend on private randomization, or on past noise beyond what
the public history reveals, are outside this class, and the statements
below for ``any profile'' refer to this class. The \textit{signal size} is
\(d_t=\mu_t^+-\mu_t^-\). Given the profile, Bayes' rule is
\begin{equation}\label{br:eq:bayes}
\ell_{t+1}=\ell_t+d_t\Bigl(\frac{y_t}{s}-\frac{\mu_t^++\mu_t^-}{2}\Bigr),
\qquad\text{so that under }v=\pm1:\quad \ell_{t+1}=\ell_t\pm\frac{d_t^2}{2}+d_tZ_t .
\end{equation}
Put \(m_t=\E[(v-P_{t+1})^2\mid y_0,\dots,y_t]=\sech^2(\ell_{t+1}/2)\). The
normalized aggregate rent and the lifetime-weighted error are
\[
\Theta=\frac qs\sum_{t\ge0}q^t\,\E\bigl[x_t(v-P_{t+1})\bigr],\qquad
f=(1-q)\sum_{t\ge0}q^t\,\E\bigl[(v-P_t)^2\bigr],\qquad P_0=0,
\]
and the per-insider rent in a symmetric profile is \(\pi_n=s\Theta/n\).

\begin{definition}[symmetric Markov equilibrium]\label{br:def:eq}
A measurable \(a:\R\to\R\) is a symmetric Markov equilibrium for \(n\)
insiders if, when each type-\(+1\) insider orders \(s\,a(\ell)\) and each
type-\(-1\) insider orders \(-s\,a(-\ell)\) at public state \(\ell\), and the
market maker updates by \eqref{br:eq:bayes} with
\(d(\ell)=n\,(a(\ell)+a(-\ell))\), no insider can raise his expected
discounted profit from any state by any strategy adapted to \(v\) and the
public history, and that profit is finite. Its value for a type-\(+1\)
insider at state \(\ell\) is written \(sW(\ell)\); by symmetry the value of a
type-\(-1\) insider is \(sW(-\ell)\), and \(\Theta_n=nqW(0)\).
\end{definition}

Two consequences of the definition are used. Since never trading is
feasible, \(W\ge0\). Since a one-auction deviation followed by equilibrium
play is feasible, for every \(\ell\) and every order \(sY\),
\begin{equation}\label{br:eq:oneshot}
W(\ell)\ \ge\ Y\,\E\,p(\ell^+)+q\,\E\,W(\ell^+),\qquad
\ell^+=\ell+d(\ell)\bigl(Y-a(\ell)\bigr)+\tfrac12d(\ell)^2+d(\ell)Z,
\end{equation}
with equality at \(Y=a(\ell)\). Here \eqref{br:eq:bayes} was used with
\(v=+1\): the deviator shifts the flow by \(s(Y-a)\), and the other
insiders and the market maker follow the profile.

\subsection{Information inequalities for arbitrary profiles}

\begin{lemma}[flow identity and information]\label{br:lem:flow}
For any profile and any \(t\), conditionally on the public history,
\[
\frac1s\,\E\bigl[x_t(v-P_{t+1})\bigr]=\frac{d_t}{2}\,\E[m_t],\qquad
I_t:=H(\ell_t)-\E\,H(\ell_{t+1})\ \ge\ \frac{d_t^2}{8}\,\E[m_t],
\]
and \(\sum_{t\ge0}\E\,I_t\le\ln2\).
\end{lemma}
\begin{proof}
Write \(x_t/s=c_t+\tfrac{d_t}2v\) with \(c_t=(\mu_t^++\mu_t^-)/2\) known
publicly. Since \(P_{t+1}\) is the conditional mean of \(v\) given
information that contains \(c_t\) and \(d_t\),
\(\E[c_t(v-P_{t+1})]=0\) and \(\E[v(v-P_{t+1})]=\E[(v-P_{t+1})^2]\). This
is the identity. Conditionally on the history, \(y_t/s-c_t=\tfrac{d_t}2v+Z_t\)
is a Gaussian channel with input \(v\) of unit power and signal-to-noise
ratio \(\gamma=d_t^2/4\), and \(I_t\) is its mutual information. By the
identity of \citet{guoshamaiverdu2005},
\(I(\gamma)=\tfrac12\int_0^\gamma\mmse(u)\,du\), valid for every input law
of finite variance, where \(\mmse(u)\) is the minimum mean-square error of
the input at signal-to-noise ratio \(u\) (here for the two-point input
with the current public belief as prior);
\(\mmse\) is nonincreasing, so \(I(\gamma)\ge\tfrac\gamma2\mmse(\gamma)\).
The sum telescopes: \(\sum_{t<T}\E I_t=\ln2-\E H(\ell_T)\le\ln2\).
\end{proof}

\begin{theorem}[entropy and error ceiling]\label{br:thm:ceil}
For any \(n\), any profile and any \(q\in(0,1)\),
\[
\Theta\ \le\ q\,\sqrt{2\ln2\ \sum_{t\ge0}q^{2t}\,\E[m_t]}
\ \le\ \sqrt{2\ln2\;\frac{q\,(f-(1-q))}{1-q}} .
\]
\end{theorem}
\begin{proof}
By Lemma~\ref{br:lem:flow} and the Cauchy--Schwarz inequality,
\[
\frac\Theta q=\sum_tq^t\,\E\Bigl[\frac{d_t}{2}m_t\Bigr]
=\sum_t\E\Bigl[\frac{d_t\sqrt{m_t}}{2\sqrt2}\cdot q^t\sqrt{2m_t}\Bigr]
\le\Bigl(\sum_t\E\frac{d_t^2m_t}{8}\Bigr)^{1/2}\Bigl(2\sum_tq^{2t}\E m_t\Bigr)^{1/2},
\]
and the first factor is at most \(\sqrt{\ln2}\). For the second
inequality, \(m_t\) has the same expectation as \((v-P_{t+1})^2\) and
\(q^{2t}\le q^t\), so
\(\sum_{t\ge0}q^{2t}\E m_t\le q^{-1}\sum_{t\ge1}q^t\E(v-P_t)^2=(f/(1-q)-1)/q\).
\end{proof}

\begin{corollary}[rent is controlled by the price error]\label{br:cor:pif}
For every \(n\), every \(\Delta>0\) and every profile in which the \(n\)
insiders share the aggregate rent equally,
\[
\pi_n\ \le\ \frac{\sigma}{n}\sqrt{\frac{2\ln2\,f_n}{\nu}} .
\]
In particular \(\pi_n\to0\) along any family of profiles, equilibrium or
not, whose lifetime-weighted error tends to zero.
\end{corollary}
\begin{proof}
\(\pi_n=s\Theta/n\), \(s^2=\sigma^2\Delta\), and
\(q\Delta/(1-q)=\Delta/(e^{\nu\Delta}-1)\le1/\nu\).
\end{proof}

The model-free ceiling \(\Theta\le q/\sqrt{1-q^2}\) does not involve
\(f\). Theorem~\ref{br:thm:ceil} is specific to a fundamental of finite
entropy. For the duopoly it reduces the question \(\pi_2\to0\) to the
question whether prices become accurate in calendar time \(o(1)\).

\begin{theorem}[windowed information bound]\label{br:thm:win}
Let \(L>0\) and suppose that in some profile \(d_t\ge d_->0\) whenever
\(|\ell_t|\le L\). Let \(R=\Theta/q\) and
\(\Hb=\sum_{t\ge0}q^t\,\E\,H(\ell_{t+1})\). Then
\[
R\ \le\ \frac{4}{d_-}\bigl(\ln2-(1-q)\,\Hb\bigr)+2e^{-L/2}\sqrt{\frac{2\ln2}{1-q^2}},
\qquad R^2\le2\,\Hb .
\]
\end{theorem}
\begin{proof}
Split \(R=\sum_tq^t\E[\tfrac{d_t}2m_t]\) according to whether
\(|\ell_t|\le L\). On the window, \(\tfrac{d_t}2\E m_t\le\tfrac4{d_-}\cdot\tfrac{d_t^2}{8}\E m_t\le\tfrac4{d_-}I_t\),
and \(I_t\ge0\) off the window, so the window part is at most
\(\tfrac4{d_-}\sum_tq^t\E I_t\). Summation by parts gives
\(\sum_tq^t\E I_t=H(\ell_0)-(1-q)\sum_{t\ge0}q^t\E H(\ell_{t+1})=\ln2-(1-q)\Hb\).
Off the window, Lemma~\ref{br:lem:flow} gives
\(\tfrac{d_t}2\E m_t\le\sqrt{2I_t\,\E m_t}\) and
\(\E[m_t\mid\ell_t]\le\sech^2(\ell_t/2)\le4e^{-L}\), because the
mean-square error is a supermartingale. By Cauchy--Schwarz the remaining
part is at most
\((2\sum_t\E I_t)^{1/2}(4e^{-L}\sum_tq^{2t})^{1/2}\). Finally
\(\sech^2(\ell/2)=4\varsigma\bar\varsigma\le H(\ell)/\ln2\), so
\(\sum_tq^{2t}\E m_t\le\Hb/\ln2\) and Theorem~\ref{br:thm:ceil} gives
\(R^2\le2\Hb\).
\end{proof}

Dropping the discount term and letting \(L\to\infty\) gives
\(\Theta\le4q\ln2/\inf d\) (Corollary~\ref{ba:thm:bound}). The term
\(-(1-q)\Hb\) is the one used in the proof of Theorem~\ref{br:thm:main}.

\subsection{Structure of a symmetric Markov equilibrium}

\begin{proposition}[a priori facts]\label{br:prop:apriori}
In every symmetric Markov equilibrium with \(n\) insiders:
\textup{(a)} \(d(\ell)>0\) for every \(\ell\);
\textup{(b)} \(a(0)=d(0)/(2n)>0\);
\textup{(c)} if \(d(0)\le1\), then
\(W(0)\,d(0)\ge p(1)\,(1-0.4\,d(0))(1-\tfrac12d(0)^2)\ge0.16\), and
consequently \(d(0)\ge\min\{1,\;0.13\,n\sqrt{q(1-q)}\}\).
\end{proposition}
\begin{proof}
(a) If \(d(\ell)=0\), the state does not move in \eqref{br:eq:oneshot} and
the right side is at least \(Y\,p(\ell)\), unbounded in \(Y\). If
\(d(\ell)<0\), let \(Y\to+\infty\): then \(\ell^+\to-\infty\) in
probability, \(\E p(\ell^+)\to2\) and the right side is again unbounded,
since \(W\ge0\). Both contradict the finiteness of \(W\). (b) is the
definition of \(d\) at \(\ell=0\). (c) Choose \(Y\) in
\eqref{br:eq:oneshot} with \(d(Y-a(0))+\tfrac12d^2=1\), \(d=d(0)\). Then
\(Y\ge(1-\tfrac12d^2)/d\) by (b), and
\(\E p(1+dZ)\ge p(1)\,\E e^{-dZ^+}\ge p(1)(1-d/\sqrt{2\pi})\) because
\(p(u+x)\ge p(u)e^{-x^+}\). Drop the continuation value, which is
nonnegative. The last claim follows from
\(nqW(0)=\Theta_n\le\sqrt{2\ln2\,q/(1-q)}\), which is
Theorem~\ref{br:thm:ceil} with \(f\le1\).
\end{proof}

Part (c) says that the signal size at the prior is never below the
monopoly scale \(\sqrt{1-q}\). The duopoly question is whether it is of a
larger order.

\paragraph{Heat form.} Let \(\mathcal G_t\) be the heat semigroup,
\(\mathcal G_tg(x)=\E\,g(x+\sqrt tZ)\), and put
\[
V(\ell)=e^{\ell/2}W(\ell),\qquad c(\ell)=e^{\ell/2}p(\ell)=\sech(\ell/2),
\]
\[
V_e(\ell)=V(\ell)+V(-\ell),\qquad V_o(\ell)=V(\ell)-V(-\ell).
\]
By the Cameron--Martin formula,
\(\E\,g(\ell+\tfrac t2+\sqrt tZ)=e^{-t/8}e^{-\ell/2}\mathcal G_t(e^{\cdot/2}g)(\ell)\).
The aggregate ex ante value at belief \(\ell\) is
\(n[\varsigma(\ell)W(\ell)+\bar\varsigma(\ell)W(-\ell)]=\tfrac n2\,c(\ell)V_e(\ell)\).

\begin{proposition}[uninformed deviations]\label{br:prop:heat}
Let \(n=2\), fix \(\ell\), and write \(d=d(\ell)\), \(t=d^2\) and
\(\Psi_\ell(x)=\tfrac d2\mathcal G_tc(x)+q\,\mathcal G_tV_e(x)\). In every symmetric Markov
equilibrium, for all \(x\in\R\),
\begin{equation}\label{br:eq:D2}
\Psi_\ell(x)\ \le\ e^{t/8}\Bigl[\cosh\frac{x-\ell}{2}\,V_e(\ell)+\sinh\frac{x-\ell}{2}\,V_o(\ell)\Bigr],
\end{equation}
with equality at \(x=\ell\). Hence
\begin{equation}\label{br:eq:E}
\Psi_\ell(\ell)=e^{t/8}V_e(\ell),\qquad
\Psi_\ell'(\ell)=\tfrac12e^{t/8}V_o(\ell),\qquad
\Psi_\ell''(\ell)\le\tfrac14\Psi_\ell(\ell).
\end{equation}
None of these relations contains the individual orders \(a(\pm\ell)\).
\end{proposition}
\begin{proof}
In heat form \eqref{br:eq:oneshot} with \(y=d(Y-a)\) reads
\(e^{t/8}e^{y/2}V(\ell)\ge(a(\ell)+\tfrac yd)\mathcal G_tc(\ell+y)+q\mathcal G_tV(\ell+y)\).
The same inequality at state \(-\ell\) with shift \(-y\), reflected, is
\(e^{t/8}e^{-y/2}V(-\ell)\ge(a(-\ell)-\tfrac yd)\mathcal G_tc(\ell+y)+q\mathcal G_t[V(-\,\cdot)](\ell+y)\),
because \(d\) and \(c\) are even. Add the two and use
\(a(\ell)+a(-\ell)=d/2\). Equality holds at \(y=0\), where each inequality
is the value equation. The relations \eqref{br:eq:E} are the conditions of
order zero, one and two for the difference of the two sides of
\eqref{br:eq:D2} to have a minimum at \(x=\ell\); the right side of
\eqref{br:eq:D2} solves \(u''=u/4\).
\end{proof}

The sum of the two inequalities is the statement that an extra order which
does not depend on the type (an uninformed order \(sy/d\)) does not raise
the ex ante payoff. The curvature bound in \eqref{br:eq:E} says that the
joint value, smoothed at the local signal scale, is concave relative to
the solutions of \(u''=u/4\). What \eqref{br:eq:D2} does not give is the
first-order equation of the informed order, which in the same notation
involves the odd part \(a(\ell)-a(-\ell)\); see Section~\ref{br:sec:open}.

\subsection{Selling out along the demand curve}

\begin{lemma}[sell-out bound]\label{br:lem:sell}
Let \(n\ge1\), \(L\ge1\), \(A\ge0\) and \(0<d_+\le1\). Suppose that a
symmetric Markov equilibrium satisfies, for all \(u\in[-L,L-1)\),
\[
a(u)\ge-A\qquad\text{and}\qquad d(u)\le d_+ .
\]
For \(\eta\in(0,1]\) let \(r=\eta/d_+\),
\(T=(L+\tfrac32)\max\{e^{-r^2/2},\,e^{L-L^2/(2d_+^2)}\}\) and
\[
\delta=\frac{A\,d_++\tfrac12d_+^2}{\eta}+\eta+0.4\,d_++\frac{T+(1-q)(2L+2)}{\eta}.
\]
If \(\delta<1\), then
\[
W(u)\ \ge\ \frac{1-\delta}{d_+}\,\bigl(\Pi(u)-\Pi(L-1)\bigr)\qquad\text{for all }u\in[-L,L-1],
\]
and in particular \(W(0)\ge(1-\delta-4e^{-L})\,2\ln2/d_+\).
\end{lemma}
\begin{proof}
Let \(b=(1-\delta)/d_+\), \(\Pi_L=\Pi(L-1)\), and
\(G(x)=(\Pi(x)-\Pi_L)^+\) for \(x\ge-L\), \(G(x)=0\) for \(x<-L\). Call
\([-L,L-1)\) the action region; \(G=0\) to the right of it.

\textit{Step 1: a one-step inequality.} Fix \(u\) in the action region,
\(d=d(u)\), and choose in \eqref{br:eq:oneshot} the order
\(Y=a(u)+(\eta-\tfrac12d^2)/d\), so that \(u^+=u+\eta+dZ\). Then
\(Y\ge\eta/d_+-A-d_+/2=(\eta/d_+)(1-\beta)\) with
\(\beta=(Ad_++\tfrac12d_+^2)/\eta\le\delta<1\). Since
\(p(u+x)\ge p(u)e^{-x^+}\) and \((\eta+dZ)^+\le\eta+dZ^+\),
\[
\E\,p(u^+)\ge p(u)\,e^{-\eta}\,\E e^{-dZ^+}\ge p(u)\,e^{-\eta}(1-0.4\,d_+).
\]
Next, \(G(x)\ge\Pi(x)-\Pi_L-\Pi(x)\mathbf 1\{x<-L\}\). By convexity of
\(\Pi\), \(\E\,\Pi(u^+)\ge\Pi(u+\eta)\ge\Pi(u)-\eta\,p(u)\). On
\(\{u^+<-L\}\) one has \(Z<-z_0\) with \(z_0=(u+L+\eta)/d\), and
\(\Pi(u^+)\le2\ln2+2L+2d|Z|\), so
\(\E[\Pi(u^+);u^+<-L]\le(L+\tfrac32)e^{-z_0^2/2}\). If \(u\le0\) then
\(z_0\ge r\) and \(p(u)\ge1\); if \(u>0\) then \(z_0\ge L/d_+\) and
\(p(u)\ge e^{-L}\). In both cases the tail is at most \(T\,p(u)\). Hence
\(\E\,G(u^+)\ge G(u)-(\eta+T)\,p(u)\), where \(G(u)=\Pi(u)-\Pi_L>0\), and
therefore \(q\,\E\,G(u^+)\ge G(u)-(\eta+T)\,p(u)-(1-q)\,G(u)\).
Finally \(G\le\Pi\le(2L+2)\,p\) on \([-L,\infty)\). Collecting terms,
\begin{align*}
&Y\,\E p(u^+)+qb\,\E G(u^+)-b\,G(u)\\
&\qquad\ge p(u)\Bigl[\frac{\eta}{d_+}(1-\beta)e^{-\eta}(1-0.4d_+)-b(\eta+T)-b(1-q)(2L+2)\Bigr]\\
&\qquad\ge\frac{\eta\,p(u)}{d_+}\Bigl[1-\beta-\eta-0.4d_+-(1-\delta)\Bigl(1+\frac{T+(1-q)(2L+2)}{\eta}\Bigr)\Bigr]\ \ge0
\end{align*}
by the choice of \(\delta\).

\textit{Step 2: comparison.} Let \(\chi=W-b\,G\). By Step 1 and
\eqref{br:eq:oneshot}, \(\chi(u)\ge q\,\E\,\chi(u^+)\) in the action region.
Outside it \(G=0\) and \(W\ge0\), so \(\chi\ge0\). Everywhere
\(\chi\ge-b\,\Pi(-L)\), because \(W\ge0\) and \(G\le\Pi(-L)\). Let \((u_k)\) be the chain \(u_{k+1}=u_k+\eta+d(u_k)Z_k\)
stopped at its exit time \(\tau\) from the action region. Iterating,
\(\chi(u)\ge\E[q^{k\wedge\tau}\chi(u_{k\wedge\tau})]\ge-q^kb\,\Pi(-L)\) for every
\(k\), and \(k\to\infty\) gives \(\chi\ge0\). At \(u=0\) use
\(\Pi(0)=2\ln2\) and \(\Pi(L-1)\le2e^{1-L}\).
\end{proof}

The lemma does not use the number of insiders, and it does not use the
regularity of \(d\): the deviator is charged the worst signal size on the
window. For a monopolist it is consistent with the leading-order value
\(W=\int_\ell^\infty p/d\) of \eqref{ba:eq:lead}. Hypothesis
\(a\ge-A\) is needed because a type-\(+1\) insider whose equilibrium order
is a large sale cannot avoid moving the state when he deviates.

\subsection{The duopoly bound}

\begin{theorem}[conditional duopoly bound]\label{br:thm:main}
Let \(n=2\), \(L\ge3\), \(A\ge0\), and consider a symmetric Markov
equilibrium with discount \(q=1-\varepsilon\) such that, for
\(|\ell|\le L\),
\[
\textup{(B)}\quad a(\ell)\ge-A,\qquad\qquad
\textup{(F)}\quad d_-\le d(\ell)\le d_+=(1+\omega)\,d_-,\quad d_+\le1 .
\]
Let \(\delta\) be as in Lemma~\ref{br:lem:sell} for some \(\eta\in(0,1]\).
Then \(x:=\Theta_2\sqrt\varepsilon\) satisfies
\begin{align*}
\textup{(i)}\quad& x\le\frac{4\ln2\,\sqrt\varepsilon}{d_-}+2.36\,e^{-L/2},\\
\textup{(ii)}\quad& x\le\max\Bigl\{2\sqrt{\ln2\,(\delta+4e^{-L}+\omega)},\ 2.36\,e^{-L/6}\Bigr\}.
\end{align*}
Bound \textup{(i)} holds for every \(n\) and needs only \(d\ge d_-\) on the
window.
\end{theorem}
\begin{proof}
Let \(R=2W(0)=\Theta_2/q\) and \(F=2e^{-L/2}\sqrt{2\ln2/(1-q^2)}\), so
\(F\sqrt\varepsilon\le2\sqrt{2\ln2}\,e^{-L/2}=:\varrho\le2.36\,e^{-L/2}\).
(i) is Theorem~\ref{br:thm:win} without the discount term. For (ii) we may
assume \(\delta':=\delta+4e^{-L}<1\), since otherwise the right side
exceeds \(\sqrt{2\ln2}\), which bounds \(x\) by Theorem~\ref{br:thm:ceil}. Lemma~\ref{br:lem:sell} gives
\(R\ge(4\ln2/d_+)(1-\delta')\) and Theorem~\ref{br:thm:win} gives
\(R\le(4/d_-)(\ln2-\varepsilon\Hb)+F\). Therefore
\[
\varepsilon\,\Hb\ \le\ \ln2\Bigl(1-\frac{1-\delta'}{1+\omega}\Bigr)+\frac{F\,d_-}{4}
\ \le\ \ln2\,(\delta'+\omega)+\frac{F\,d_-}{4}.
\]
By Theorem~\ref{br:thm:win} again, \(R^2\le2\Hb\) and, if \(R>F\),
\(d_-\le4\ln2/(R-F)\). Put \(x_R=R\sqrt\varepsilon\ge x\). If
\(x_R\le2\varrho\) then \(x\le4.72\,e^{-L/2}\le2.36\,e^{-L/6}\) for
\(L\ge3\). Otherwise \(R-F\ge R/2\) and
\[
x_R^2\le2\varepsilon\Hb\le2\ln2\,(\delta'+\omega)+\frac{4\ln2\,\varrho}{x_R},
\]
so either \(x_R^2\le4\ln2\,(\delta'+\omega)\) or
\(x_R^3\le8\ln2\,\varrho\le13.1\,e^{-L/2}\).
\end{proof}

Bound (i) is useful when \(d_-\gg\sqrt\varepsilon\) is known, as it is
numerically. Bound (ii) needs no lower bound on the signal size: it says
that a small signal size defeats itself. Together they give an a priori
statement.

\begin{corollary}[the one-insider window opens]\label{br:cor:window}
Let \(q_k\uparrow1\) and let \(a_k\) be symmetric Markov duopoly
equilibria at discount \(q_k\). Suppose \(\inf_k\inf_\ell a_k(\ell)>-\infty\) and, for every
fixed \(L\),
\(\sup_{|\ell|\le L}d_k(\ell)\big/\allowbreak\inf_{|\ell|\le L}d_k(\ell)\to1\). Then
\(\Theta_2(q_k)\sqrt{1-q_k}\to0\). With \(q=e^{-\nu\Delta}\) this is
\(\pi_2(\Delta_k)\to0\). The interval
\((\pi_2(\Delta_k),\pi_1(\Delta_k))\) of entry costs at which exactly one
insider enters then opens to \((0,\lim\pi_1)\) whenever the monopoly rent
has a positive limit (for the continuous-time value \(\kappa G_{\max}\)
and its discrete counterpart see Section~\ref{mod:n1}).
\end{corollary}
\begin{proof}
Fix \(L\ge3\) and \(\theta\in(0,\tfrac12)\). Along the subsequence with
\(d_{-}\ge\theta\), (i) gives
\(\limsup x\le2.36\,e^{-L/2}\). Along the subsequence with \(d_-<\theta\),
eventually \(d_+\le2\theta\), and (ii) with \(\eta=\sqrt\theta\) gives
\(\limsup x\le\max\{2\sqrt{\ln2\,(\delta_\theta+4e^{-L})},\allowbreak 2.36e^{-L/6}\}\),
where
\[
\delta_\theta=\frac{2A\theta+2\theta^2}{\sqrt\theta}+\sqrt\theta+0.8\,\theta
+\frac{L+\tfrac32}{\sqrt\theta}\max\bigl\{e^{-1/(8\theta)},\,e^{L-L^2/(8\theta^2)}\bigr\}
\]
(the term \((1-q_k)(2L+2)/\eta\) vanishes in the limit). Let
\(\theta\downarrow0\) and then \(L\to\infty\).
\end{proof}

\begin{corollary}[a power bound]\label{br:cor:rate}
Let \(A\ge1\) and \(\varepsilon=1-q\le10^{-6}\). If a symmetric Markov
duopoly equilibrium satisfies \textup{(B)} and \textup{(F)} on the window
\(L=0.6\ln(1/\varepsilon)+12\) with \(\omega\le\varepsilon^{1/5}\), then
\[
\Theta_2\ \le\ 2\sqrt{(2A+4)\ln2}\;\varepsilon^{-2/5},
\qquad\text{that is}\qquad \pi_2=O(\Delta^{1/10}) .
\]
\end{corollary}
\begin{proof}
If \(d_-\ge\varepsilon^{2/5}\), (i) gives
\(x\le(4\ln2+2.36e^{-6})\varepsilon^{1/10}\le2.8\,\varepsilon^{1/10}\). If
\(d_-<\varepsilon^{2/5}\), then \(d_+\le2\varepsilon^{2/5}\); take
\(\eta=\varepsilon^{1/5}\). Then \(r\ge\tfrac12\varepsilon^{-1/5}\ge7.9\),
and
\[
\delta\le2A\varepsilon^{1/5}+2\varepsilon^{3/5}+\varepsilon^{1/5}+0.8\,\varepsilon^{2/5}
+\bigl(T+\varepsilon(2L+2)\bigr)\varepsilon^{-1/5}\le(2A+2)\,\varepsilon^{1/5},
\]
the last step because
\(2\varepsilon^{2/5}+0.8\varepsilon^{1/5}+(T+\varepsilon(2L+2))\varepsilon^{-2/5}\le1\)
for \(\varepsilon\le10^{-6}\).
With \(4e^{-L}\le\varepsilon^{1/5}\) and \(\omega\le\varepsilon^{1/5}\),
(ii) gives \(x\le\max\{2\sqrt{\ln2\,(2A+4)},\allowbreak 2.36e^{-2}\}\,\varepsilon^{1/10}\).
\end{proof}

The exponent \(2/5\) is not sharp. Corollary~\ref{bd:cor:A} improves it
to \(1/3\) under one-sided hypotheses that are not comparable with
\textup{(B)} and \textup{(F)}. The formal expansion of
Section~\ref{mod:ba} gives \(1/6\), and on the computed branch
\(\Theta_2(1-q)^{1/6}\) is constant to three digits for
\(1-q\le10^{-6}\).
The loss has two sources: with a constant \(A\) the lemma charges the
deviator a relative friction of order \(\sqrt{A\,d}\), and no use is
made of the first-order condition of the informed order. In the
expansion the balance is at relative order \(d^4\), and it appears only
in the sum of the first-order conditions of the two types
(Theorem~\ref{bd:thm:B}, Remark~\ref{bd:rem:stop}). What the corollary
establishes is that the exponent is strictly below \(1/2\) without any
expansion.

\begin{remark}[why two insiders]
For \(n\) insiders the same two bounds read
\(nW(0)\ge(1-\delta')\allowbreak\cdot 2n\ln2/d_+\) and
\(nW(0)\le(4/d_-)(\ln2-\varepsilon\Hb)+F\). For \(n=1\) half of the budget
is free, \(\varepsilon\Hb\) can be of order one, and the price error can
persist for a time of order \(1/\varepsilon\). For \(n=2\) the budget is
exhausted at leading order. For \(n\ge3\) the two bounds give
\(2n(1-\delta')/(1+\omega)\le4+F\,d_-/\ln2\), which fails once
\(\delta'\), \(\omega\) and \(F\,d_-\) are small: under \textup{(B)} and
\textup{(F)} no equilibrium with such a signal size exists, in agreement
with the bounded \(\Theta_3,\Theta_4\) found numerically.
\end{remark}

\subsection{Numerical verification}\label{br:sec:num}

A numerical check in the companion repository tests every inequality of
this section: the elementary inequalities used in the proofs;
the one-step inequality of Lemma~\ref{br:lem:sell} for 4000 random parameter
draws; Lemma~\ref{br:lem:flow} and Theorems~\ref{br:thm:ceil} and~\ref{br:thm:win}
for random signal-size functions that are not equilibria; and, on the
symmetric equilibrium computed by Newton iteration and continuation from
\(q=0\) (grid \(|\ell|\le32\), spacing \(0.1\)), Proposition~\ref{br:prop:apriori},
relations \eqref{br:eq:D2} and \eqref{br:eq:E}, Lemma~\ref{br:lem:sell} and
Theorem~\ref{br:thm:main}. Table~\ref{br:tab:num} reports the window \(L=10\).

\begin{table}[ht]\centering\small
\begin{tabular}{lrrrrrrrr}
\toprule
\(1-q\) & \(\Theta_2\) & \(x\) & \(f_2\) & \(d(0)\) & \(A\) & \(\omega\) & bound (i) & Thm.~\ref{br:thm:ceil}\\
\midrule
\(10^{-1}\) & 0.7937 & 0.25098 & \(1.81\cdot10^{-1}\) & 1.9293 & 0.0000 & 0.625 & 0.4704 & 0.30365\\
\(10^{-2}\) & 1.6445 & 0.16445 & \(3.40\cdot10^{-2}\) & 1.3328 & 0.0400 & 0.571 & 0.2239 & 0.17920\\
\(10^{-3}\) & 2.6618 & 0.08417 & \(6.59\cdot10^{-3}\) & 0.9325 & 0.0206 & 0.386 & 0.1099 & 0.08770\\
\(10^{-4}\) & 4.0374 & 0.04037 & \(1.32\cdot10^{-3}\) & 0.6507 & 0.0093 & 0.229 & 0.0585 & 0.04117\\
\(10^{-5}\) & 5.9878 & 0.01894 & \(2.74\cdot10^{-4}\) & 0.4511 & 0.0038 & 0.125 & 0.0353 & 0.01911\\
\(10^{-6}\) & 8.8100 & 0.00881 & \(5.75\cdot10^{-5}\) & 0.3108 & 0.0014 & 0.065 & 0.0248 & 0.00885\\
\(10^{-7}\) & 12.932 & 0.00409 & \(1.22\cdot10^{-5}\) & 0.2131 & 0.0005 & 0.032 & 0.0200 & 0.00410\\
\bottomrule
\end{tabular}
\caption{Computed duopoly branch. \(x=\Theta_2\sqrt{1-q}\); \(A=\max(0,-\min a)\) and
\(\omega=d_+/d_--1\) on \(|\ell|\le10\); bound (i) of Theorem~\ref{br:thm:main}; the
last column is \(q\sqrt{2\ln2\sum q^{2t}\E m_t}\,\sqrt{1-q}\).}\label{br:tab:num}
\end{table}

The hypotheses hold with room on the branch: the
informed never sell more than \(0.04\,s\), and \(\omega\) halves with each
decade of \(1-q\), close to the rate \((1-q)^{1/3}\) predicted by the
expansion. The ceiling of
Theorem~\ref{br:thm:ceil} is nearly attained: the ratio of bound to value
falls from \(1.21\) at \(q=0.9\) to \(1.002\) at \(1-q=10^{-7}\), so the
duopoly rent equals \(\sqrt{2\ln2\,f_2/(1-q)}\) to leading order. Bound
(ii) is weak at accessible discounts (\(1.62\) at \(1-q=10^{-7}\), above
the model-free ceiling \(q/\sqrt{1-q^2}\cdot\sqrt{1-q}\le0.7071\)). The a
priori bound obtained by taking the worse of (i) and (ii) over all
admissible signal sizes, with \(A=1\) and \(\omega=(1-q)^{1/5}\), falls
below \(0.7071\) only for \(1-q\) below about \(10^{-6}\) and then decays
with exponent \(0.100\): \(0.288\), \(0.091\), \(0.029\) at
\(1-q=10^{-10},10^{-15},10^{-20}\). Theorem~\ref{br:thm:main}(ii) is thus informative only in the limit; at
the values of \(q\) that can be computed, bound (i) is the quantitative
one.

\subsection{What is not proved}\label{br:sec:open}

\textit{Existence.} No existence theorem for the symmetric Markov
equilibrium is given, for any \(q>0\). All statements here are of the form
``every equilibrium satisfies''.

\textit{The two hypotheses.} \textup{(B)} and \textup{(F)} are verified
numerically on one branch and are consistent with the expansion, but they
are not derived. The obstruction is specific. The relations that do not
involve individual orders, \eqref{br:eq:D2} and \eqref{br:eq:E}, control the
even part of the value only up to second order. The equation that fixes
the signal size comes from the informed first-order condition, which
contains the odd part \(a(\ell)-a(-\ell)\) of the order. In a slowly
varying equilibrium this odd part is \(-\tfrac d2\tanh(\ell/2)-d'\) to
leading order and is small. In general it need not be. A formal
computation in the small-signal limit shows that the two second-order
conditions, for the two types at the same belief, bound \(a'(\ell)\) from
above and \((a(-\cdot))'(\ell)\) from below, and therefore leave
\(d'=2(a'+(a(-\cdot))')\) unrestricted: a profile in which large purchases of one type are offset
by large sales of the other, varying on the scale of \(d\) itself, is not
excluded by any local condition used here. Excluding it requires a
regularity theorem for the fixed point, which we do not have.

\textit{The sharp exponent.} The value \(1/6\) and the constant
\(0.88009\) remain formal for equilibria. Section~\ref{bd:sec:d4} proves
the conditional exponent \(1/3\) (Corollary~\ref{bd:cor:A}), and it
proves the first two orders of the expansion with a remainder for the
profile with a constant signal size (Theorem~\ref{bd:thm:B}), for which
\(0.88009\) is the constant of a power law
(Corollary~\ref{bd:cor:frozenlaw}). The step from that profile to an
equilibrium is a linear-response estimate
(Proposition~\ref{bd:prop:reduction}), which is open. A sharper sell-out
friction does not appear to be a route to \(1/6\)
(Remark~\ref{bd:rem:stop}).

\textit{Uniqueness and other branches.} Nothing is claimed.

\textit{Relation to the literature.} Theorem~\ref{br:thm:ceil} combines
the identity of \citet{guoshamaiverdu2005} with the profit identity of
Lemma~\ref{br:lem:flow}. We know of no earlier statement of it for insider
trading with a discrete fundamental, and a targeted literature search
found none, either for it or for the bounds of Theorem~\ref{br:thm:main}
and Corollary~\ref{br:cor:rate}. To our knowledge they are new.
\par\endgroup

% ===== module ba =====
\begingroup
\providecommand{\E}{}\renewcommand{\E}{\mathbb E}
\providecommand{\mmse}{}\renewcommand{\mmse}{\mathrm{mmse}}
\providecommand{\Agg}{}\renewcommand{\Agg}{\mathrm{Agg}}
\section{The binary duopoly at small auction intervals: a formal matched expansion}\label{mod:ba}

\noindent
Table~\ref{ng:tab:dyn} leaves open how the binary duopoly rent
\(\Theta_2(q)=\Agg_2/(\sigma\sqrt{\Sigma_0\Delta})\) behaves as
\(q\uparrow1\): on \(q\le0.99\) it rises by about \(0.37\) per unit of
\(\ln\frac1{1-q}\). This section derives, by a matched expansion in the
per-auction signal size, the power law
\[
\Theta_2(q)\simeq K\,(1-q)^{-1/6},\qquad K=4\ln2\,\lambda^{1/6}=0.88009\ldots,
\]
with \(\lambda\) an explicit ratio of integrals (Formal
result~\ref{ba:res:main}). The duopoly rent is then of order
\(\Delta^{1/3}\): it vanishes as \(\Delta\downarrow0\), more slowly than
the Gaussian \(\Delta^{1/2}\), and it is not of the form
\(\sqrt\Delta\,\ln(1/\Delta)\). Numerical solutions down to
\(1-q=10^{-10}\) agree with the constant to \(0.3\%\). The negative
orders at extreme correct beliefs reported in Numerical
result~\ref{ng:find:duo} are the term \(-d'/2\) of the leading-order
policy.

\emph{Status.} The expansion is formal. It assumes that a symmetric
Markov equilibrium exists and that its signal size varies slowly in the
public belief, and it has no remainder estimate for an equilibrium. It
is not a proof of existence, of convergence, or of the exponent. The
only proved statement in this section is Corollary~\ref{ba:thm:bound}.
The rigorous counterparts are in Sections~\ref{mod:br}
and~\ref{bd:sec:d4}. Two parts of the expansion are theorems there, for
the profile with a constant signal size: the cancellation at orders
\(1\) and \(\bar d^{\,2}\) and the two source terms \(S_2\) and \(S_e\)
of \eqref{ba:eq:solv}, with an explicit remainder
(Theorem~\ref{bd:thm:B}); and the constants \(\lambda\) and \(K\), as
the constants of the power law of that family of profiles
(Corollary~\ref{bd:cor:frozenlaw}). The operator \(M\) of
\eqref{ba:eq:solv}, the solvability argument, and every statement of
Formal result~\ref{ba:res:main} about an equilibrium remain formal; an
upper bound with the exponent \(1/3\) in place of \(1/6\) is proved
under hypotheses on the equilibrium (Corollary~\ref{bd:cor:A}).

\emph{Notation.} As in Section~\ref{mod:br}: \(\varsigma\) is the logistic
function, \(\varepsilon=1-q\), \(a(\ell)\) the order of a type-\(+1\)
insider in units of \(s\), \(d\) the signal size. In this section
\(\lambda\) denotes the solvability constant of
Formal result~\ref{ba:res:main} (not a price impact), \(\bar d\) the
leading-order signal size, \(w=\varsigma(\ell)\) the public probability
of \(v=+1\), and \(\mathcal T_t\) the semigroup defined below.

\subsection{Setting}
\(v=\pm1\) with equal probability, \(n\) insiders, noise \(sZ\) per auction,
Bayesian price \(\tanh(\ell/2)\), discount \(q=1-\varepsilon\). A type-\(+1\)
insider orders \(s\,a(\ell)\), a type-\(-1\) insider \(-s\,a(-\ell)\). Put
\(d(\ell)=n\,(a(\ell)+a(-\ell))\), \(t=d^2\),
\(p(\ell)=1-\tanh(\ell/2)=2\varsigma(-\ell)\).
Under \(v=+1\), \(\ell'=\ell+t/2+dZ\), so \(\E f(\ell')=(\mathcal T_tf)(\ell)\) with
\(\mathcal T_t=e^{t\mathcal A}\), \(\mathcal A=\tfrac12(\partial^2+\partial)\). For a
symmetric Markov equilibrium (Definition~\ref{br:def:eq}) with a
differentiable value \(sW\), the value equation and the first-order
condition of \eqref{br:eq:oneshot} are
\begin{equation}\label{ba:eq:sys}
W=a\,\mathcal T_tp+q\,\mathcal T_tW,\qquad \mathcal T_tp+a\,d\,\mathcal T_tp'+q\,d\,\mathcal T_tW'=0,
\end{equation}
where \(\mathcal T_t\) is applied at fixed \(t\) and then evaluated at \(t=d(\ell)^2\),
and \(\Theta_n=nqW(0)\).

\subsection{An identity and a bound}
\begin{corollary}[information bound]\label{ba:thm:bound}
In any profile of the binary game with \(n\) insiders
(Section~\ref{br:sec:setting}) in which the signal size satisfies
\(d_t\ge d_*>0\) in every auction, the expected aggregate profit in
auction \(t\) is \(s\,\E[\tfrac{d_t}{2}m_t]\), where
\(m_t=\E[(v-P_{t+1})^2\mid y_0,\dots,y_t]\), and
\[
\Theta\ \le\ \frac{4q\ln2}{d_*}.
\]
\end{corollary}
\begin{proof}
The identity is Lemma~\ref{br:lem:flow}. By the same lemma
\(\tfrac{d_t}2\E m_t\le(4/d_t)\,\E I_t\le(4/d_*)\,\E I_t\) and
\(\sum_t\E I_t\le\ln2\), so
\(\Theta/q=\sum_tq^t\,\E[\tfrac{d_t}2m_t]\le4\ln2/d_*\).
\end{proof}
Consequently \(\Theta\) can be unbounded along a family of equilibria only if
the signal size per auction tends to zero somewhere along the path.

\subsection{Small signal size}
The rest of the section is formal. Let \(d\to0\). Then \(a=O(d)\) and
the leading terms of \eqref{ba:eq:sys} are
\(p+dW'=0\) and \(a\,p=-d^2\mathcal AW+\varepsilon W\), so
\begin{equation}\label{ba:eq:lead}
W(\ell)=\int_\ell^\infty\frac{p}{d},\qquad
a(\ell)=\frac{d(\ell)\,\varsigma(-\ell)}2-\frac{d'(\ell)}2+\varepsilon\frac{W(\ell)}{p(\ell)} .
\end{equation}
Inserting \(a\) into \(d=n(a(\ell)+a(-\ell))\), and using that \(d\) is even,
\begin{equation}\label{ba:eq:tri}
\Bigl(\frac1n-\frac12\Bigr)d(\ell)=\varepsilon\Bigl[\frac{W(\ell)}{p(\ell)}+\frac{W(-\ell)}{p(-\ell)}\Bigr].
\end{equation}
The right side is positive. This separates three cases at leading order.
\begin{itemize}
\item \(n=1\): \eqref{ba:eq:tri} is solved by
\(d=\sqrt{2\varepsilon}\,\varphi(\Phi^{-1}(w))/(w(1-w))\), and then
\(\Theta_1=W(0)=(\pi\varepsilon)^{-1/2}\), where \(\pi=3.14159\ldots\) This
is the continuous-time monopoly value of \citet{backbaruch2004}, that is
\(\kappa=\sqrt{2/\pi}\) in Corollary~\ref{ng:cor:binary}, recovered from the
discrete system.
\item \(n\ge3\): the left side is negative. There is no small-\(d\) solution;
\(d\) stays of order one and \(\Theta_n\) stays bounded (numerically
\(\Theta_3\to0.42903\), \(\Theta_4\to0.20408\)).
\item \(n=2\): the left side is zero. Every even \(d\) solves the leading
order, and the size of \(d\) is fixed only by a solvability condition two
orders higher. This is the source of the exponent \(1/6\).
\end{itemize}

\subsubsection{The duopoly solvability condition}
Write \(d=\bar d\,(1+\bar d^{\,2}\eta+\dots)\) with \(\bar d\) constant and
\(\eta\) even, expand \eqref{ba:eq:sys} in \(\bar d^{\,2}\), and set
\(\varepsilon=\lambda\,\bar d^{\,6}\). Solve the
two equations of \eqref{ba:eq:sys} order by order for \(W'\) and \(a\); the
requirement is \(a(\ell)+a(-\ell)=d/2\). With \(w=\varsigma(\ell)\) and
\(m=w(1-w)\), the result, obtained in exact rational arithmetic, is that
the requirement is an identity at orders \(1\) and
\(\bar d^{\,2}\) for every even \(\eta\), and at order \(\bar d^{\,4}\) it reads
\begin{equation}\label{ba:eq:solv}
\underbrace{-\tfrac38\eta''+\tfrac18\tanh(\ell/2)\,\eta'}_{M\eta}
=\underbrace{\frac{m(1-12m)}{24}}_{S_2}+\lambda\,S_e,
\end{equation}
\[
S_e(\ell)=(1+e^{\ell})\ln(1+e^{-\ell})+(1+e^{-\ell})\ln(1+e^{\ell}).
\]
With \(g=\eta'\) (odd) and \(h=\cosh^{-2/3}(\ell/2)\), \eqref{ba:eq:solv} is
\((hg)'=-\tfrac83h\,(S_2+\lambda S_e)\). Because \(g(0)=0\), \(g\) grows like
\(e^{\ell/3}\), which is incompatible with a slowly varying solution, unless
\(\int_0^\infty h\,(S_2+\lambda S_e)=0\). Now
\(\int_0^\infty hS_2=-\tfrac{13}{1056}B(\tfrac43,\tfrac12)\). (In this
subsection \(h\), \(g\) and \(m\) are the local functions just defined.)

\begin{result}[duopoly exponent and constant]\label{ba:res:main}
Under the assumptions stated at the head of this section (existence, a
slowly varying signal size, validity of the expansion to order
\(\bar d^{\,4}\)),
\[
\lambda=\frac{\frac{13}{1056}B(\frac43,\frac12)}{\int_0^\infty\cosh^{-2/3}(\ell/2)\,S_e(\ell)\,d\ell}
=1.022943\ldots\times10^{-3},
\]
\[
d\simeq\Bigl(\frac{1-q}{\lambda}\Bigr)^{1/6}=3.1503\,(1-q)^{1/6},\qquad
\Theta_2(q)\simeq\frac{4\ln2}{d}=0.88009\,(1-q)^{-1/6}.
\]
\end{result}
Here \(W=\frac2d\ln(1+e^{-\ell})\): the continuation value is \(2/d\) times the
surprisal \(-\ln\varsigma(\ell)\) of the truth, and \(\Theta_2=2W(0)=4\ln2/d\)
attains the bound of Corollary~\ref{ba:thm:bound} at leading order. With
\(q=e^{-\nu\Delta}\), the aggregate duopoly rent
\(\Agg_2=\sigma\sqrt\Delta\,\Theta_2\) is of order \(\Delta^{1/3}\). The
signal-to-noise ratio per auction is of order \(\Delta^{1/3}\), so
learning takes calendar time of order \(\Delta^{2/3}\).

\paragraph{Optimality at leading order.} A deviation that moves the next state
to \(x\) instead of \(\ell\) costs an order of \((x-\ell)/d\) and earns
\(u(x)=\frac{x-\ell}{d}p(x)+W(x)\). Since \(W'=-p/d\),
\(u'(x)=(x-\ell)p'(x)/d\), which is positive for \(x<\ell\) and negative for
\(x>\ell\). So the stationary point is the global maximum at leading order.

\subsubsection{Negative orders at extreme correct beliefs}
By \eqref{ba:eq:lead}, \(a\simeq\frac d2\varsigma(-\ell)-\frac{d'}2\) (up to the
discount term). The first part is exponentially small in \(\ell\), while \(d\)
increases with \(|\ell|\), so \(a<0\) far out. The value of the insider is
proportional to \(1/d\); where the market's learning speed rises with
\(\ell\), a purchase moves the belief to a region in which the remaining
information is revealed faster, and the insider sells a little to avoid
it. For \(n=2\),
\(a\simeq\frac{\bar d}2\varsigma(-\ell)-\frac{\bar d^{\,3}}2g(\ell)\) with
\[
g(\ell)=\frac{8}{3h(\ell)}\int_\ell^\infty h\,(S_2+\lambda S_e)\ \sim\ 8\lambda(\ell+4).
\]
The sign changes near \(e^{-\ell^*}=8\lambda\,\bar d^{\,2}(\ell^*+4)\), that is
\(\ell^*=\tfrac13\ln\frac1{1-q}+O(\ln\ln\frac1{1-q})\). The expansion is
uniform only while \(\bar d^{\,2}\eta\) is small, \(\ell\ll\bar d^{\,-1}\).

\subsection{Numerical comparison}
The system \eqref{ba:eq:sys} is solved by Newton iteration with analytic
Jacobian, unknowns \(a(\ell)\) and \(W(\ell)/p(\ell)\), 8-point
interpolation, and continuation from \(q=0\); for \(1-q\le10^{-5}\) it is
also started directly from \eqref{ba:eq:lead}. The values for
\(q\le0.99\) agree with Table~\ref{ng:tab:dyn}.

\begin{numresult}[duopoly branch down to \(1-q=10^{-10}\)]\label{ba:num:branch}
\mbox{}
\begin{center}\small
\begin{tabular}{lrrrr}
\toprule
\(1-q\) & \(\Theta_2\) & \(d(0)\) & \(\Theta_2(1-q)^{1/6}\) & \(\Theta_2 d(0)/4\ln2\)\\
\midrule
\(10^{-2}\) & 1.6445 & 1.3328 & 0.7633 & 0.7906\\
\(5\cdot10^{-3}\) & 1.9245 & 1.1965 & 0.7958 & 0.8306\\
\(2\cdot10^{-3}\) & 2.3267 & 1.0382 & 0.8259 & 0.8713\\
\(10^{-3}\) & 2.6619 & 0.9325 & 0.8418 & 0.8953\\
\(10^{-4}\) & 4.0377 & 0.6506 & 0.8699 & 0.9475\\
\(10^{-5}\) & 5.989 & 0.4510 & 0.8791 & 0.9742\\
\(10^{-6}\) & 8.81 & 0.3107 & 0.881 & 0.9876\\
\(10^{-7}\) & 12.93 & 0.2130 & 0.881 & 0.9941\\
\(10^{-8}\) & 18.97 & 0.1456 & 0.881 & 0.9972\\
\(10^{-9}\) & 27.85 & 0.0993 & 0.881 & 0.9987\\
\(10^{-10}\) & 40.9 & 0.0676 & 0.882 & 0.9994\\
\bottomrule
\end{tabular}
\end{center}
The last two columns are computed from the unrounded \(\Theta_2\) and
\(d(0)\); at \(1-q=10^{-10}\) the rounded entries of the row do not
reproduce them to the digits shown.
The product \(\Theta_2(1-q)^{1/6}\) lies between \(0.8806\) and \(0.8820\)
for \(1-q=10^{-7},\dots,10^{-10}\), against \(K=0.88009\). The gap
\(1-\Theta_2d(0)/4\ln2\) scales as \((1-q)^{1/3}\), and
\(d(0)(1-q)^{-1/6}\), extrapolated in \((1-q)^{1/3}\), gives \(3.1488\)
against \(3.1503\). At \(1-q=10^{-10}\) the computed \(d(\ell)-d(0)\) and
\(a(\ell)\), including the negative values, match the formulae above
within \(3\%\) for \(5\le\ell\le20\). For \(n=1\) the computed
\(\Theta_1\sqrt{\pi\varepsilon}\) is \(0.99987\), and for \(n=3,4\) the
computed \(\Theta_n\) and \(d(0)\) stay bounded. The binary \(\Theta_2\)
exceeds the Gaussian duopoly value for \(q>0.99270\), and therefore
passes the Gaussian supremum \(C_2=1.8366\). No profitable one-shot
deviation was found for \(|\ell|\le10\) (checked up to \(1-q=10^{-7}\)).
\end{numresult}

Truncation and grid effects reach about \(10^{-3}\) in relative terms in
\(\Theta_2\) below \(1-q=10^{-7}\); at \(10^{-11}\) double precision is no
longer enough. The local slope \(d\Theta_2/d\ln\frac1{1-q}\) is
\(\Theta_2/6\) asymptotically; the value \(0.36\)--\(0.38\) seen on
\(q\in[0.9,0.99]\) in Numerical result~\ref{ng:find:duo} is a transient of
the power law and not a logarithmic rate.

\subsection{What is not established}
Existence and uniqueness of the equilibrium; a remainder estimate for the
expansion around an equilibrium (for the profile with a constant signal
size it is Theorem~\ref{bd:thm:B}, and the missing step is the
linear-response estimate of Proposition~\ref{bd:prop:reduction}); the
exclusion of solutions that are not slowly varying (the
condition used for \eqref{ba:eq:solv}); the far field
\(\ell\gtrsim\bar d^{\,-1}\); other equilibrium branches than the one
continued from \(q=0\). Corollary~\ref{ba:thm:bound} is rigorous, but it
needs a lower bound on \(d\), which is available only numerically. The
\(n=1\) and \(n\ge3\) statements after \eqref{ba:eq:tri} are formal in the
same sense. A targeted literature search found no earlier statement of the rate
\(\Delta^{1/3}\) for a binary value. The literature on continuous-time
limits of Kyle models with several identically informed insiders
\citep{holdensubrahmanyam1992,backcaowillard2000} treats a Gaussian
value, for which the rate is \(\Delta^{1/2}\).
\par\endgroup

% ===== module bd =====
\begingroup
\providecommand{\E}{}\renewcommand{\E}{\mathbb E}
\providecommand{\R}{}\renewcommand{\R}{\mathbb R}
\providecommand{\sech}{}\renewcommand{\sech}{\operatorname{sech}}
\providecommand{\Hb}{}\renewcommand{\Hb}{\overline{H}}
\providecommand{\cG}{}\renewcommand{\cG}{\mathcal G}
\providecommand{\cK}{}\renewcommand{\cK}{\mathcal K}
\providecommand{\cD}{}\renewcommand{\cD}{\mathcal D}
\section[The binary duopoly at small signal size]{The binary duopoly at small signal size: exponent \texorpdfstring{\(1/3\)}{1/3} and the order-\texorpdfstring{\(d^4\)}{d4} incentive of the constant-signal profile}\label{bd:sec:d4}

\noindent
In the binary game with two identically informed insiders the rent per
auction is governed by the signal size \(d\) per auction, and the formal
expansion of Section~\ref{mod:ba} fixes the size of \(d\) only at the
fourth relative order in \(d\): the first two orders cancel between the
two types. Section~\ref{mod:br} proves \(\Theta_2\le C\varepsilon^{-2/5}\)
under two hypotheses on the equilibrium, where \(\varepsilon=1-q\). This
section asks how much of the gap between the exponents \(2/5\) and
\(1/6\) can be closed by proof. Three things are established.
\begin{enumerate}
\item The sell-out argument is sharpened. A deviator who sells along the
demand curve in steps of size \(\eta\) loses a relative amount of order
\(A\,d/\eta+\eta\); the window tail of Lemma~\ref{br:lem:sell} disappears,
and only a one-sided window and a weighted flatness defect are needed
(Lemma~\ref{bd:lem:sell}). This gives
\(\Theta_2\le C\varepsilon^{-1/3}\), that is \(\pi_2=O(\Delta^{1/6})\),
for every symmetric Markov duopoly equilibrium that satisfies the two
hypotheses of Definition~\ref{bd:def:hyp} (Theorem~\ref{bd:thm:A},
Corollary~\ref{bd:cor:A}).
\item For the profile with a constant signal size \(d\) all objects are
explicit. The common marginal incentive of the two types to change the
signal size is computed exactly and expanded: up to a remainder with
explicit constants it equals \(d^{2}S_2(\ell)+\varepsilon d^{-4}S_e(\ell)\),
where \(S_2\) and \(S_e\) are the two source terms of the formal
solvability condition \eqref{ba:eq:solv} (Theorem~\ref{bd:thm:B}).
Consequently no equilibrium has a constant signal size \(d\le0.2\)
(Corollary~\ref{bd:cor:noflat}), and the family of constant-signal
profiles obeys a power law with the constant \(0.88009\) of Formal
result~\ref{ba:res:main} (Corollary~\ref{bd:cor:frozenlaw}).
\item The step from the constant-signal profile to an equilibrium is
reduced to one inequality, a linear-response estimate
(Proposition~\ref{bd:prop:reduction}). The estimate holds on the
numerically computed branch with an error of order \(d^2\). It is not
proved.
\end{enumerate}
The exponent \(1/6\) for equilibria is therefore not proved, and
existence of the equilibrium remains open. What changes against
Sections~\ref{mod:br} and~\ref{mod:ba} is the proved conditional exponent
(\(2/5\) becomes \(1/3\)), the form of the hypotheses (one-sided and
weighted), and the status of the fourth-order term: its two coefficient
functions are theorems for the constant-signal profile, with a remainder,
and the gap to equilibria is one named inequality.

\begin{center}\small
\begin{tabular}{>{\raggedright\arraybackslash}p{0.60\textwidth}>{\raggedright\arraybackslash}p{0.31\textwidth}}
\toprule
Statement & Status\\
\midrule
Sell-out bound with friction \(A d_+/\eta+\eta+0.4\,d_+\), one-sided window, no tail term (Lemma~\ref{bd:lem:sell}) & proved, every equilibrium\\
\(\Theta_2\le C\varepsilon^{-1/3}\), \(\pi_2=O(\Delta^{1/6})\) (Theorem~\ref{bd:thm:A}, Corollary~\ref{bd:cor:A}) & proved for equilibria that satisfy \textup{(B\(_+\))} and weighted flatness\\
Exact formulas for the constant-signal profile (Proposition~\ref{bd:prop:frozen}) & proved\\
\(\cD=tS_2+\varepsilon t^{-2}S_e+\rho\) with an explicit bound on \(\rho\) (Theorem~\ref{bd:thm:B}) & proved\\
No equilibrium with constant signal size \(d\le0.2\) (Corollary~\ref{bd:cor:noflat}) & proved\\
Rent of every constant-signal profile, \(4\ln2/d-d/4+d^3/96\) (Proposition~\ref{bd:prop:rent}) & proved\\
Frozen power law \(\Theta=K\varepsilon^{-1/6}(1+O(\varepsilon^{1/3}))\), \(K=0.88009\) (Corollary~\ref{bd:cor:frozenlaw}) & proved for the frozen family; constants use three integrals evaluated by quadrature\\
Reduction of the equilibrium exponent \(1/6\) to a linear-response bound (Proposition~\ref{bd:prop:reduction}) & proved as an implication\\
The linear-response bound itself & numerical only; open\\
Existence of the equilibrium; \textup{(B\(_+\))} and weighted flatness for an arbitrary equilibrium & open\\
\bottomrule
\end{tabular}
\end{center}

\emph{Notation.} The setting and the notation are those of
Section~\ref{br:sec:setting} with \(n=2\): \(p(\ell)=1-\tanh(\ell/2)\),
\(\Pi(\ell)=2\ln(1+e^{-\ell})\), \(c(\ell)=\sech(\ell/2)\),
\(\varepsilon=1-q\), \(a(\ell)\) is the order of a type-\(+1\) insider in
units of \(s\), \(d(\ell)=2(a(\ell)+a(-\ell))\) the signal size,
\(sW(\ell)\) the value, and \(\Theta_2=2qW(0)\). As in
Section~\ref{mod:ba}, \(\lambda\) is the solvability constant, \(M\) the
operator and \(S_2\), \(S_e\) the source terms of \eqref{ba:eq:solv}, and
\(h=\cosh^{-2/3}(\ell/2)\). In this section \(t=d^2\) for a constant
\(d\), \(\cD\) is the normalized defect of Definition~\ref{bd:def:frozen}
(the letter \(\Delta\) keeps its meaning as the auction interval),
\(\zeta\) is a Fourier variable, \(\vartheta\) is the weighted flatness
defect, and \(\kappa_L\) is the linear-response error of
Section~\ref{bd:sec:lr}, not a rent constant. Three facts from
Section~\ref{mod:br} are used.
\begin{itemize}
\item[(O)] One-shot deviations: inequality \eqref{br:eq:oneshot} holds
for every \(\ell\) and every real \(Y\), with equality at \(Y=a(\ell)\),
and \(W\ge0\).
\item[(I)] The windowed information bound (Theorem~\ref{br:thm:win}): if
\(d\ge d_->0\) on \(|\ell|\le L\), then with \(R=\Theta_2/q\) and
\(\Hb=\sum_tq^t\,\E H(\ell_{t+1})\),
\[
R\le\frac{4}{d_-}\bigl(\ln2-\varepsilon\Hb\bigr)+2e^{-L/2}\sqrt{\frac{2\ln2}{1-q^2}},\qquad R^2\le2\Hb .
\]
\item[(C)] The entropy ceiling \(\Theta_2\sqrt\varepsilon\le\sqrt{2\ln2}\)
(Theorem~\ref{br:thm:ceil} with \(f\le1\)) and the flow identity
(Lemma~\ref{br:lem:flow}): in any profile the aggregate rent is
\(\Theta/q=\sum_tq^t\,\E[\tfrac{d_t}2m_t]\) with
\(m_t=\sech^2(\ell_{t+1}/2)\).
\end{itemize}

\subsection{Selling out with linear friction}

\begin{lemma}[sell-out bound with linear friction]\label{bd:lem:sell}
Let \(L_1\ge1\), \(A\ge0\), \(0<d_+\le1\) and \(\eta>0\) with
\(\theta:=2\eta/d_+^2\ge1\). Let \(D\) be a nondecreasing function on
\([-1,L_1-1)\) with \(D\le d_+\), extended by \(D(x)=D(-1)\) for
\(x<-1\). Suppose that a symmetric Markov equilibrium
(Definition~\ref{br:def:eq}, with any number of insiders) satisfies, for
all \(u\in[-1,L_1-1)\),
\[
a(u)\ge-A\qquad\text{and}\qquad 0<d(u)\le D(u).
\]
Put
\[
\delta=\frac{A\,d_++\tfrac12d_+^2}{\eta}+\eta+0.4\,d_++\frac{1.8\,\varepsilon}{\eta}.
\]
If \(\delta<1\), then for all \(u\in[-1,L_1-1]\)
\[
W(u)\ \ge\ (1-\delta)\Bigl[\int_u^{L_1-1}\frac{p}{D}-\frac{2.63\,e^{-\theta(u+1)}}{D(-1)}\Bigr].
\]
\end{lemma}
\begin{proof}
Let \(b=1-\delta\) and \(G(x)=\int_x^{L_1-1}p/D\) for \(x\le L_1-1\),
\(G(x)=0\) for \(x\ge L_1-1\). Since \(p/D\) is positive and
nonincreasing, \(G\) is convex and nonincreasing on \(\R\), and for
\(u\ge-1\)
\begin{equation}\label{bd:eq:Gp}
G(u)\le\frac{\Pi(u)}{D(u)}\le\frac{1.8\,p(u)}{D(u)},
\end{equation}
because \(\Pi/p=(1+e^{\ell})\ln(1+e^{-\ell})\) is decreasing and equals
\(1.7964\) at \(\ell=-1\).

\textit{Step 1: a one-step inequality.} Fix \(u\in[-1,L_1-1)\), write
\(d=d(u)\), and choose in \eqref{br:eq:oneshot} the order
\(Y=a(u)+(\eta-\tfrac12d^2)/d\), so that \(u^+=u+\eta+dZ\). Then
\(Y\ge\eta/D(u)-A-d_+/2\ge(\eta/D(u))(1-\beta)\) with
\(\beta=(Ad_++\tfrac12d_+^2)/\eta\le\delta<1\). Since
\((\ln p)'\in(-1,0)\), one has \(p(u+x)\ge p(u)e^{-x^+}\) for all \(x\);
moreover \((\eta+dZ)^+\le\eta+dZ^+\). Hence
\[
\E\,p(u^+)\ge p(u)\,e^{-\eta}\,\E e^{-dZ^+}\ge p(u)\,e^{-\eta}(1-0.4\,d_+),
\]
the last step because \(\E Z^+=1/\sqrt{2\pi}<0.4\). By Jensen's
inequality and convexity,
\(\E\,G(u^+)\ge G(u+\eta)\ge G(u)-\eta\,p(u)/D(u)\). With
\eqref{bd:eq:Gp},
\(q\,\E\,G(u^+)\ge G(u)-\bigl(\eta+1.8\,\varepsilon\bigr)p(u)/D(u)\).
Hence
\begin{align*}
&Y\,\E p(u^+)+qb\,\E G(u^+)-b\,G(u)\\
&\qquad\ge\frac{\eta\,p(u)}{D(u)}\Bigl[(1-\beta)e^{-\eta}(1-0.4d_+)-(1-\delta)\Bigl(1+\frac{1.8\,\varepsilon}{\eta}\Bigr)\Bigr]\ \ge0,
\end{align*}
since the bracket is at least
\(1-\beta-\eta-0.4d_+-1+\delta-1.8\varepsilon/\eta=0\).

\textit{Step 2: comparison.} Let \(\chi=W-bG\). By Step 1 and
\eqref{br:eq:oneshot}, \(\chi(u)\ge q\,\E\chi(u^+)\) on \([-1,L_1-1)\).
Let \((u_k)\) be the chain \(u_{k+1}=u_k+\eta+d(u_k)Z_k\) started at
\(u_0=u\) and stopped at its exit time \(\tau\) from \([-1,L_1-1)\). To
the right of the interval \(G=0\) and \(\chi=W\ge0\). To the left,
\(\chi(x)\ge-bG(x)\ge-b\,\Pi(x)/D(-1)\). Inside,
\(\chi\ge-b\,\Pi(-1)/D(-1)\). Iterating,
\(\chi(u)\ge\E[q^{k\wedge\tau}\chi(u_{k\wedge\tau})]\) for every \(k\);
the contribution of \(\{\tau>k\}\) is at least \(-q^kb\,\Pi(-1)/D(-1)\),
which tends to zero because \(q<1\), and therefore
\[
\chi(u)\ \ge\ -\frac{b}{D(-1)}\,\E\bigl[\Pi(u_\tau);\ \tau<\infty,\ u_\tau<-1\bigr].
\]

\textit{Step 3: the exit to the left.} For \(d\le d_+\),
\(\E\,e^{-\theta(\eta+dZ)}=e^{-\theta\eta+\theta^2d^2/2}\le1\), so
\(e^{-\theta u_{k\wedge\tau}}\) is a positive supermartingale and
\(\E[e^{-\theta u_\tau};\tau<\infty]\le e^{-\theta u}\). Since
\((\ln\Pi)'=-p/\Pi\in(-1,0)\), for \(x<-1\) one has
\(\Pi(x)\le\Pi(-1)e^{-(x+1)}\le2.63\,e^{-\theta(x+1)}\), because
\(\Pi(-1)=2.6266\) and \(\theta\ge1\). Therefore the expectation in
Step 2 is at most \(2.63\,e^{-\theta(u+1)}\).
\end{proof}

The lemma differs from Lemma~\ref{br:lem:sell} in four respects. The
hypotheses are needed on \([-1,L_1-1)\) only, so nothing is assumed
about the orders of an insider at beliefs on the wrong side beyond
\(-1\). The tail term \((L+\tfrac32)e^{-r^2/2}/\eta\) is replaced by a term of
relative size \(1.9\,e^{-2\eta/d_+^2}\), which allows a step \(\eta\) of
order \(d_+\).
The discount term is \(1.8\,\varepsilon/\eta\) in place of
\((2L+2)\varepsilon/\eta\). And the signal size is charged through a
monotone majorant, not through its supremum.

\begin{definition}[one-sided hypotheses]\label{bd:def:hyp}
Let \(L\ge3\) and \(1\le L_1\le L+1\). For a symmetric Markov duopoly
equilibrium put \(d_-=\inf_{|\ell|\le L}d\), let \(D\) be a nondecreasing
majorant of \(d\) on \([-1,L_1-1)\) with \(\sup D=d_+\), and define the
\emph{weighted flatness defect}
\[
\vartheta=1-\frac{d_-}{2\ln2}\int_0^{L_1-1}\frac{p}{D}\ \in(0,1].
\]
Hypothesis \textup{(B\(_+\))} with constant \(A\ge0\) is \(a(u)\ge-A\)
for all \(u\in[-1,L_1-1)\).
\end{definition}

Since \(D\ge d\ge d_-\) on \([0,L_1-1)\subset[-L,L]\),
\(\vartheta\ge\Pi(L_1-1)/(2\ln2)\ge e^{-L_1}\), with \(\vartheta=1\)
exactly when \(L_1=1\). If \(D\equiv d_+=(1+\omega)d_-\), then
\(\vartheta\le\omega+4e^{-L_1}\), so \(\vartheta\) is never worse than
the flatness \(\omega\) of hypothesis \textup{(F)} in
Theorem~\ref{br:thm:main}. It is better when \(d\) grows slowly in
\(|\ell|\): the weight \(p\) decays like \(2e^{-\ell}\), so growth of the
signal size at large beliefs is discounted.

\begin{theorem}[duopoly bound under one-sided hypotheses]\label{bd:thm:A}
In the situation of Definition~\ref{bd:def:hyp},
\(x:=\Theta_2\sqrt\varepsilon\) satisfies \textup{(i)}. If in addition
\textup{(B\(_+\))} holds with constant \(A\), \(d_+\le1\), and \(\eta>0\)
is such that \(\theta=2\eta/d_+^2\ge1\), then, with \(\delta\) as in
Lemma~\ref{bd:lem:sell}, \textup{(ii)} holds:
\begin{align*}
\textup{(i)}\quad& x\le\frac{4\ln2\,\sqrt\varepsilon}{d_-}+2.36\,e^{-L/2},\\
\textup{(ii)}\quad& x\le\max\Bigl\{2\sqrt{\ln2\,\bigl(\delta+1.9\,e^{-\theta}+\vartheta\bigr)},\ 2.36\,e^{-L/6}\Bigr\}.
\end{align*}
\end{theorem}
\begin{proof}
(i) is (I) without the discount term, as in Theorem~\ref{br:thm:main}.
For (ii) assume \(\delta'':=\delta+1.9e^{-\theta}+\vartheta<1\);
otherwise the right side exceeds \(\sqrt{2\ln2}\) and (C) applies. The
equilibrium satisfies the hypotheses of Lemma~\ref{bd:lem:sell}, because
\(d>0\) by Proposition~\ref{br:prop:apriori}(a). At \(u=0\) the lemma
gives
\[
R=2W(0)\ge2(1-\delta)\Bigl[\frac{2\ln2}{d_-}(1-\vartheta)-\frac{2.63\,e^{-\theta}}{D(-1)}\Bigr]\ge\frac{4\ln2}{d_-}\bigl(1-\delta''\bigr),
\]
because \(D(-1)\ge d(-1)\ge d_-\) and \(2.63/(2\ln2)\le1.9\). With (I),
\(\varepsilon\Hb\le\ln2\,\delta''+T_Ld_-/4\), where
\(T_L=2e^{-L/2}\sqrt{2\ln2/(1-q^2)}\) and
\(T_L\sqrt\varepsilon\le\varrho:=2.36\,e^{-L/2}\). Let
\(x_R=R\sqrt\varepsilon\ge x\). If \(x_R\le2\varrho\), then
\(x\le4.72\,e^{-L/2}\le2.36\,e^{-L/6}\) for \(L\ge3\). Otherwise
\(R-T_L\ge R/2\), so \(d_-\le4\ln2/(R-T_L)\le8\ln2/R\) by (I), and
\(x_R^2\le2\varepsilon\Hb\le2\ln2\,\delta''+4\ln2\,\varrho/x_R\). Hence
either \(x_R^2\le4\ln2\,\delta''\) or
\(x_R^3\le8\ln2\,\varrho\le13.1\,e^{-L/2}\), and \(13.1^{1/3}\le2.36\).
\end{proof}

\begin{corollary}[exponent \(1/3\)]\label{bd:cor:A}
Let \(\varepsilon\le10^{-3}\), \(L=\ln(1/\varepsilon)+6\), \(A_1\ge0\) and
\(\varpi\ge0\). Suppose that a symmetric Markov duopoly equilibrium
satisfies, for some \(L_1\in[1,L+1]\) and some nondecreasing majorant
\(D\) as in Definition~\ref{bd:def:hyp},
\[
a(u)\ge-A_1d_+\ \text{ on }[-1,L_1-1),\qquad d_+\le2d_-,\qquad\vartheta\le\varpi\,\varepsilon^{1/3}.
\]
Then
\[
\Theta_2\ \le\ 2\sqrt{\ln2\,(4A_1+4.11+\varpi)}\ \varepsilon^{-1/3},\qquad\text{that is}\qquad\pi_2=O(\Delta^{1/6}).
\]
\end{corollary}
\begin{proof}
If \(d_-\ge\varepsilon^{1/3}\), (i) gives
\(x\le4\ln2\,\varepsilon^{1/6}+2.36e^{-3}\varepsilon^{1/2}\le2.8\,\varepsilon^{1/6}\),
and \(2\sqrt{4.11\ln2}>3.3\). If \(d_-<\varepsilon^{1/3}\), then
\(d_+\le2\varepsilon^{1/3}\le0.2\); take \(\eta=\varepsilon^{1/3}\), so
\(\theta\ge\tfrac12\varepsilon^{-1/3}\ge5\). With \(A=A_1d_+\),
\((A\,d_++\tfrac12d_+^2)/\eta\le(4A_1+2)\varepsilon^{1/3}\),
\(0.4d_+\le0.8\varepsilon^{1/3}\),
\(1.8\varepsilon/\eta\le0.18\varepsilon^{1/3}\) and
\(1.9e^{-\theta}\le1.9\exp(-\tfrac12\varepsilon^{-1/3})\le0.13\varepsilon^{1/3}\),
so
\(\delta+1.9e^{-\theta}+\vartheta\le(4A_1+4.11+\varpi)\varepsilon^{1/3}\),
and \(2.36e^{-L/6}\le0.87\varepsilon^{1/6}\). Apply (ii). Finally
\(\pi_2=s\Theta_2/2\) with \(s=\sigma\sqrt\Delta\) and
\(\varepsilon\ge\nu\Delta(1-\nu\Delta/2)\).
\end{proof}

The condition \(\vartheta\le\varpi\varepsilon^{1/3}\) forces
\(L_1\ge\tfrac13\ln(1/\varepsilon)-\ln\varpi\), since
\(\vartheta\ge e^{-L_1}\). Hypothesis \textup{(B\(_+\))} in the form
\(a\ge-A_1d_+\) is stronger in scale than hypothesis \textup{(B)} of
Theorem~\ref{br:thm:main}, where the bound is a constant, and weaker in
extent: it concerns a one-sided window of length about
\(\tfrac13\ln(1/\varepsilon)\). With a constant \(A\) in
\textup{(B\(_+\))}, \(d_+\le2d_-\) and \(\vartheta=O(\varepsilon^{1/5})\),
the same argument with \(\eta=\varepsilon^{1/5}\) returns
\(\Theta_2=O(\varepsilon^{-2/5})\), the exponent of
Corollary~\ref{br:cor:rate}, under the one-sided window and the weighted
defect. Corollary~\ref{br:cor:rate} is therefore not superseded as a
statement: its hypotheses and those of Corollary~\ref{bd:cor:A} are not
comparable.

\begin{remark}[why this method stops at \(1/3\)]\label{bd:rem:stop}
The following is a heuristic account, not a theorem. Bound (ii) is
\(x^2\lesssim\delta+\vartheta\), and \(x\) is of order
\(\sqrt\varepsilon/d\) by the sell-out bound, so a friction
\(\delta\asymp d^k\) gives \(d\gtrsim\varepsilon^{1/(2+k)}\). The
friction of a single insider's sell-out has two parts that cannot be
avoided when only a lower bound on his equilibrium order is known. To
move the belief by \(\eta\) he trades \(a(u)+\eta/d\), and the unknown
\(a(u)\ge-A_1d\) costs a relative amount \(A_1d^2/\eta\). He is paid the
price after his trade, not the average price along the move, which costs
a relative amount of order \(\eta\). With \(\eta<d\) the noise \(dZ\) per
auction dominates the step, and a formal second-order computation
indicates that \(\int p/D\) is then a subsolution only if \(a(u)\) is
bounded below by the leading-order equilibrium order of
\eqref{ba:eq:lead} itself. So \(k=1\), which is the exponent \(1/3\),
appears to be the limit of arguments that use \textup{(B\(_+\))} and the
deviations of one insider. The balance of the formal expansion is at
\(k=4\), and it is visible only when both types are treated together:
the terms of relative order \(1\) and \(d^2\) in the two first-order
conditions cancel in the sum. Sections~\ref{bd:sec:frozen}
and~\ref{bd:sec:lr} compute that sum.
\end{remark}

\subsection{The constant-signal profile}\label{bd:sec:frozen}

Let \(\cG_s\) be the heat semigroup, \(\cG_sg(x)=\E g(x+\sqrt sZ)\), and
\[
\cK=\tfrac12\bigl(\partial_\ell^2-\tfrac14\bigr),\qquad
F(s,\ell)=e^{-s/8}\,\cG_sc(\ell)=\int_{\R}\sech(\pi\zeta)\cos(\zeta\ell)\,e^{-s\gamma(\zeta)}\,d\zeta,\qquad
\gamma(\zeta)=\frac{\zeta^2}{2}+\frac18 .
\]
The Fourier form holds because
\(\int\sech(x/2)e^{-i\zeta x}dx=2\pi\sech(\pi\zeta)\). By the
Cameron--Martin formula,
\(F(s,\ell)=e^{\ell/2}\,\E\,p(\ell+\tfrac s2+\sqrt sZ)\).

\begin{definition}[frozen profile and its defect]\label{bd:def:frozen}
Fix a constant \(d>0\), \(t=d^2\), and \(\varepsilon\in[0,1)\),
\(q=1-\varepsilon\). The \emph{frozen profile} is
\[
a_d(\ell)=\frac d4\Bigl(1+2\,\partial_\ell\ln F(t,\ell)\Bigr),
\]
and its \emph{normalized defect} is
\begin{equation}\label{bd:eq:Delta}
\cD(\ell)=\frac{1}{4c(\ell)}\Bigl[2\sum_{k\ge1}q^{k-1}F_s(kt,\ell)+\frac2t\,F(t,\ell)-F''(t,\ell)+\frac{F'(t,\ell)^2}{F(t,\ell)}\Bigr],
\end{equation}
where primes are derivatives in \(\ell\) and \(F_s=\partial_sF\). We
write \(\cD(\ell;\varepsilon)\) when the dependence on the discount
matters. In Fourier form the first three terms of the bracket are
\[
\int_{\R}\sech(\pi\zeta)\cos(\zeta\ell)\,\Bigl[-\frac{2\gamma}{e^{t\gamma}-q}+\Bigl(\frac2t+\zeta^2\Bigr)e^{-t\gamma}\Bigr]\,d\zeta .
\]
\end{definition}

\begin{lemma}[properties of \(F\)]\label{bd:lem:F}
\textup{(a)} \(\cK c^j=\tfrac18\bigl[(j^2-1)c^j-j(j+1)c^{j+2}\bigr]\), so
\(P_k:=\cK^kc\) is a polynomial in \(c\):
\begin{align*}
P_1&=-\tfrac14c^3,\qquad P_2=-\tfrac14c^3+\tfrac38c^5,\qquad
P_3=-\tfrac14c^3+\tfrac32c^5-\tfrac{45}{32}c^7,\\
P_4&=-\tfrac14c^3+\tfrac{39}{8}c^5-\tfrac{225}{16}c^7+\tfrac{315}{32}c^9,\\
P_5&=-\tfrac14c^3+15c^5-\tfrac{3285}{32}c^7+\tfrac{1575}{8}c^9-\tfrac{14175}{128}c^{11},
\end{align*}
and \(|P_k|\le\alpha_kc^3\) on \(0\le c\le1\) with
\((\alpha_1,\dots,\alpha_5)=(\tfrac14,\tfrac14,\tfrac14,\tfrac{13}{32},\tfrac{227}{128})\).\\
\textup{(b)} \(\partial_s^kF=e^{-s/8}\cG_s(P_k)\). In particular
\(-F_s=\tfrac14e^{-s/8}\cG_s(c^3)>0\), \(F\) is decreasing in \(s\),
\(0<F\le\min\{c,e^{-s/8}\}\), \(\int_0^\infty(-F_s)\,ds=c\), and for
\(k\ge1\)
\[
|\partial_s^kF|\le4\alpha_k(-F_s)\le\alpha_kF\le\alpha_kc .
\]
\textup{(c)} \(|F'|\le\tfrac12F\), \(|F_s'|\le\tfrac38F\),
\(|F_{ss}'|\le\tfrac9{16}F\).\\
\textup{(d)} \(\int_0^\infty F\,ds=2c\,S_e\), and with
\(Q(\ell):=c(\ell)^{-1}\int_0^\infty sF\,ds\):
\(\int_0^\infty s(-F_s)\,ds=2cS_e\) and
\(\int_0^\infty s^2(-F_s)\,ds=2cQ\). Moreover, with
\(\Lambda=\ln(1/c)\le|\ell|/2\),
\[
S_e\le4\Lambda+4,\qquad Q\le32\Lambda^2+64\Lambda+64\le8\,(|\ell|+3)^2 .
\]
\end{lemma}
\begin{proof}
(a) From \(c'=-\tfrac12c\tanh(\ell/2)\) and \(\tanh^2=1-c^2\),
\((c^j)''=\tfrac14c^j[j^2-j(j+1)c^2]\). The \(\alpha_k\) are the suprema
of \(|P_k|/c^3\) on \([0,1]\), attained at \(c=0\) for \(k\le3\) and at
\(c=1\) for \(k=4,5\). (b) \(\partial_sF=\cK F\) and \(\cK\) commutes
with \(\cG_s\). The bounds follow from (a), from \(c^3\le c\le1\) and
from positivity of \(\cG_s\). (c) \(|c'|\le\tfrac12c\),
\(|P_1'|=\tfrac34c^2|c'|\le\tfrac38c^3\) and
\(|P_2'|=|{-\tfrac34}+\tfrac{15}8c^2|\,c^2|c'|\le\tfrac9{16}c^3\). (d)
\(u=\int_0^\infty F\,ds\) is the bounded solution of \(-\cK u=c\), that
is \(u''-\tfrac14u=-2c\), and
\(2cS_e=4e^{\ell/2}\ln(1+e^{-\ell})+4e^{-\ell/2}\ln(1+e^{\ell})\) is a
bounded solution, by direct differentiation; the bounded solution is
unique because the homogeneous solutions are \(e^{\pm\ell/2}\). The
other two identities are integrations by parts; the boundary terms
vanish because \(F\le e^{-s/8}\). For the bounds, split the integrals at
\(s_0=8\Lambda\), where \(c=e^{-s_0/8}\), and use \(F\le c\) for
\(s\le s_0\) and \(F\le e^{-s/8}\) for \(s\ge s_0\):
\(\int_0^\infty F\le cs_0+8c\) and
\(\int_0^\infty sF\le c\,(\tfrac12s_0^2+8s_0+64)\).
\end{proof}

\begin{proposition}[the frozen profile]\label{bd:prop:frozen}
Let \(d>0\) be constant and \(t=d^2\).\\
\textup{(a)} \(0\le a_d\le d/2\) and \(2(a_d(\ell)+a_d(-\ell))=d\): the
frozen profile is a profile with constant signal size \(d\).\\
\textup{(b)} If both insiders follow it, the value of a type-\(+1\)
insider at belief \(\ell\) is \(sW_d(\ell)\) with
\[
W_d(\ell)=e^{-\ell/2}\Bigl(\tfrac12U+U'\Bigr)(\ell),\qquad
U(\ell)=\frac d2\sum_{k\ge1}q^{k-1}F(kt,\ell)=\frac d2\int_{\R}\frac{\sech(\pi\zeta)\cos(\zeta\ell)}{e^{t\gamma(\zeta)}-q}\,d\zeta ,
\]
and \(U(\ell)=e^{\ell/2}W_d(\ell)+e^{-\ell/2}W_d(-\ell)\) is the function
\(V_e\) of Section~\ref{mod:br} for this profile.\\
\textup{(c)} The derivative of the payoff of a type-\(+1\) insider at
belief \(\ell\) with respect to his own order, at the profile, is
\[
\partial_Y\Bigl[Y\,\E p(\ell^+)+q\,\E W_d(\ell^+)\Bigr]_{Y=a_d(\ell)}=2\,d^2\,p(\ell)\,\cD(\ell),
\]
with \(\ell^+\) as in \eqref{br:eq:oneshot}, and \(\cD\) is even. Thus
\(\cD(\ell)\) is, up to the positive factors \(2d^2p(\pm\ell)\), the
marginal gain of both types at public belief \(\ell\) from trading more
in the direction of their information, that is, from a larger signal
size.\\
\textup{(d)} \(\cD\) is strictly increasing in \(\varepsilon\) for fixed
\(d\) and \(\ell\).\\
\textup{(e)} If, for some \(q\in(0,1)\), a symmetric Markov duopoly
equilibrium has constant signal size \(d\), then \(a=a_d\), \(W=W_d\) and
\(\cD\equiv0\).
\end{proposition}
\begin{proof}
Put \(V=e^{\ell/2}W\). With \(y=d(Y-a)\), the Cameron--Martin formula
turns the payoff on the right of \eqref{br:eq:oneshot} into
\begin{equation}\label{bd:eq:heat}
e^{t/8}e^{\ell/2}\times\text{payoff}=e^{-y/2}\Bigl[\bigl(a(\ell)+\tfrac yd\bigr)\cG_tc(\ell+y)+q\,\cG_tV(\ell+y)\Bigr],\qquad\cG_tc=e^{t/8}F(t,\cdot),
\end{equation}
as in the proof of Proposition~\ref{br:prop:heat}.

(a) is Lemma~\ref{bd:lem:F}(c) and the evenness of \(F\) in \(\ell\).

(b) The series for \(U\) converges, because \(F(kt,\cdot)\le e^{-kt/8}\),
and it solves \(e^{t/8}U=\tfrac d2\cG_tc+q\,\cG_tU\), since
\(e^{-t/8}\cG_tF(kt,\cdot)=F((k+1)t,\cdot)\). Differentiating in \(\ell\)
and adding half of the equation, \(V:=\tfrac12U+U'\) solves
\(e^{t/8}V=a_d\,\cG_tc+q\,\cG_tV\), which is the value equation
(\eqref{bd:eq:heat} at \(y=0\)). The value of following the profile is
the series
\(\sum_{k\ge0}q^k(e^{-t/8}\cG_t)^k[e^{-t/8}a_d\,\cG_tc]\) of nonnegative
terms, and it is the unique bounded solution because \(q\,e^{-t/8}<1\).
Since \(U\) is even, \(V(\ell)+V(-\ell)=U(\ell)\).

(c) The \(y\)-derivative of the right side of \eqref{bd:eq:heat} at
\(y=0\) is
\(-\tfrac12e^{t/8}V+\tfrac1d\cG_tc+a_d(\cG_tc)'+q(\cG_tV)'\). Insert
\(V=\tfrac12U+U'\), \(a_d=\tfrac d4+\tfrac d2(\cG_tc)'/\cG_tc\), and the
once and twice differentiated equation for \(U\): the result is
\[
e^{t/8}\bigl(U''-\tfrac14U\bigr)+\tfrac1d\,\cG_tc-\tfrac d2(\cG_tc)''+\tfrac d2\,\frac{((\cG_tc)')^2}{\cG_tc}.
\]
Since \(U''-\tfrac14U=2\cK U=d\sum_kq^{k-1}F_s(kt,\cdot)\), this is
\(2d\,e^{t/8}c\,\cD\). Multiply by \(d\,e^{-t/8}e^{-\ell/2}\) and use
\(c\,e^{-\ell/2}=p\). Evenness is clear from \eqref{bd:eq:Delta}.

(d) The only dependence on \(\varepsilon\) is through
\(2\sum_{k\ge2}(q^{k-1}-1)F_s(kt)\), and \(-F_s>0\).

(e) In an equilibrium with constant signal size, the sum of the value
equations of the two types is \(e^{t/8}V_e=\tfrac d2\cG_tc+q\,\cG_tV_e\)
with \(V_e(\ell)=V(\ell)+V(-\ell)\) (Proposition~\ref{br:prop:heat}).
The aggregate ex ante value at belief \(\ell\) is \(c\,V_e\), and by (C)
it equals \(\sum_kq^k\,\E[\tfrac d2m_k]\le\tfrac d2c^2/\varepsilon\),
because the mean-square error is a supermartingale that starts at
\(c(\ell)^2\); here \(\varepsilon>0\) is used. So \(V_e\) is bounded, it
solves the same linear equation as \(U\), and \(V_e=U\). Since
\(V(-\ell)\ge0\),
\(W(\ell)=e^{-\ell/2}V(\ell)\le e^{-\ell/2}V_e(\ell)\le\tfrac{d}{2\varepsilon}\,p(\ell)\)
is bounded. Hence the payoff in \eqref{br:eq:oneshot} is a smooth
function of \(Y\), and its derivative vanishes at the maximizer
\(Y=a(\ell)\), for both types. The difference of the two first-order
conditions at \(\pm\ell\), with \(a(\ell)+a(-\ell)=d/2\), gives
\(V(\ell)-V(-\ell)=2U'(\ell)\), so \(V=\tfrac12U+U'\) and \(W=W_d\). The
difference of the two value equations then gives
\(a(\ell)-a(-\ell)=d\,(\cG_tc)'/\cG_tc\), that is \(a=a_d\). The sum of
the two first-order conditions is \(\cD=0\).
\end{proof}

\begin{theorem}[the defect to order \(d^4\), with remainder]\label{bd:thm:B}
Let \(0<t=d^2\le1\) and \(0\le\varepsilon<1\). For every \(\ell\in\R\),
\[
\cD(\ell)=t\,S_2(\ell)+\frac{\varepsilon}{t^2}\,S_e(\ell)+\rho(\ell),
\]
\[
|\rho(\ell)|\ \le\ 0.24\,t^2+\frac{\varepsilon}{2t}\,(1+0.15\,t)+0.01\,\varepsilon\,t^2S_e(\ell)+\frac{\varepsilon^2}{4t^3}\bigl(3Q(\ell)+2S_e(\ell)\bigr),
\]
with \(S_2=m(1-12m)/24\), \(m=c^2/4\), and \(S_e\) as in
\eqref{ba:eq:solv}.
\end{theorem}

By Proposition~\ref{bd:prop:frozen}(c) the marginal payoff of each type
is \(2p\,[d^4S_2+\varepsilon d^{-2}S_e+d^2\rho]\), while the individual
terms of the first-order condition are of order \(p\). The incentive is
thus of relative order \(d^4\): the terms of relative order \(1\) and
\(d^2\) vanish identically in \(\ell\), and at
\(\varepsilon\asymp d^6\) the remainder is of relative order \(d^6\).
With \(\varepsilon=\lambda'd^6\) the leading part is
\(2p\,d^4\,[S_2+\lambda'S_e]\), the right side of \eqref{ba:eq:solv}.

\begin{proof}[Proof of Theorem~\ref{bd:thm:B}]
All functions are evaluated at a fixed \(\ell\); write
\(G_k=\partial_s^kF\). Two forms of the Euler--Maclaurin formula are
used. For \(g\in C^4[0,\infty)\) with integrable derivatives vanishing at
infinity,
\begin{equation}\label{bd:eq:EM}
\sum_{k\ge1}g(kt)=\frac1t\int_0^\infty g-\frac{g(0)}2-\frac t{12}g'(0)+\frac{t^3}{720}g'''(0)+r,\qquad|r|\le\frac{t^3}{720}\int_0^\infty|g''''|,
\end{equation}
and for \(f\in C^1\) with \(f(0)=0\) and integrable derivative,
\(|\sum_{k\ge1}f(kt)-\tfrac1t\int_0^\infty f|\le\tfrac12\int_0^\infty|f'|\).

\textit{The case \(\varepsilon=0\).} By \eqref{bd:eq:EM} with \(g=G_1\)
and Lemma~\ref{bd:lem:F},
\(2\sum_kG_1(kt)=-\tfrac{2c}t-P_1-\tfrac t6P_2+r_a\) with
\(|r_a|\le\tfrac{t^3}{360}(\alpha_4+4\alpha_5)c\). By Taylor's formula,
\(\tfrac2tF(t)=\tfrac{2c}t+2P_1+tP_2+r_b\) with
\(|r_b|\le\tfrac{t^2}3\alpha_3c\), and
\(-F''(t)=-2F_s(t)-\tfrac14F(t)=-2P_1-2tP_2-\tfrac c4-\tfrac t4P_1+r_c\)
with \(|r_c|\le t^2(\alpha_3+\tfrac18\alpha_2)c\). For
\(\phi(s)=F'(s)^2/F(s)\),
\[
\partial_s^2\phi=\frac{2F_s'^2}{F}+\frac{2F'F_{ss}'}{F}-\frac{4F'F_s'F_s}{F^2}-\frac{F'^2F_{ss}}{F^2}+\frac{2F'^2F_s^2}{F^3},
\]
\[
|\partial_s^2\phi|\le\bigl(\tfrac9{32}+\tfrac9{16}+\tfrac3{16}+\tfrac1{16}+\tfrac1{32}\bigr)F=\tfrac98F,
\]
so \(\phi(t)=c'^2/c+t\,[2c'P_1'/c-c'^2P_1/c^2]+r_d\) with
\(|r_d|\le\tfrac9{16}t^2c\). Collecting, the terms in \(1/t\) cancel, the
terms of order one are \(-P_1-\tfrac c4+c'^2/c=0\) because
\(c'^2=\tfrac14c^2(1-c^2)\), and the terms of order \(t\) are, with
\(P_1'=c'\,dP_1/dc\),
\[
-\tfrac76P_2-\tfrac14P_1+\tfrac14c^2(1-c^2)\Bigl[\frac2c\,\frac{dP_1}{dc}-\frac{P_1}{c^2}\Bigr]
=\frac{c^3}{24}-\frac{c^5}{8}=4c\,S_2 .
\]
The remainder is at most
\(c\,t^2(\tfrac1{12}+\tfrac14+\tfrac1{32}+\tfrac9{16})+c\,t^3(\alpha_4+4\alpha_5)/360\);
after division by \(4c\) this is
\(0.2318\,t^2+0.0053\,t^3\le0.24\,t^2\).

\textit{The discount.} Let \(g=-G_1>0\) and
\(E=2\sum_{k\ge1}(1-q^{k-1})g(kt)\), which is \(4c\) times the difference
between \eqref{bd:eq:Delta} at \(q\) and at \(1\). For \(j\ge0\),
\(j\varepsilon-\binom j2\varepsilon^2\le1-q^j\le j\varepsilon\), hence
\(E=2\varepsilon(\Sigma_1-\Sigma_0)-E_2\) with
\(\Sigma_1=\sum_kk\,g(kt)\), \(\Sigma_0=\sum_kg(kt)\) and
\(0\le E_2\le\varepsilon^2\sum_kk^2g(kt)\). Formula \eqref{bd:eq:EM} for
\(s\mapsto s\,g(s)\), with Lemma~\ref{bd:lem:F}(d), gives
\(\Sigma_1=2cS_e/t^2-c^3/48+r_1\),
\(|r_1|\le\tfrac{t^2}{720}(3\alpha_3+16\alpha_4)c+\tfrac{t^2}{90}\alpha_5cS_e\),
and for \(g\) itself \(\Sigma_0=c/t-c^3/8+\tfrac t{12}P_2+r_0\),
\(|r_0|\le\tfrac{t^3}{720}(\alpha_4+4\alpha_5)c\). The first-order form
applied to \(s^2g(s)\), whose derivative is at most \(2sg+s^2g\) in
absolute value, gives \(\sum_kk^2g(kt)\le t^{-3}c\,[(2+t)Q+2tS_e]\).
Therefore
\begin{align*}
\Bigl|\frac{E}{4c}-\frac{\varepsilon}{t^2}S_e\Bigr|
&\le\frac\varepsilon2\Bigl[\frac1t+\frac5{48}+\frac t{48}+0.011\,t^2+0.011\,t^3\Bigr]\\
&\qquad+\frac{\alpha_5}{180}\,\varepsilon t^2S_e+\frac{\varepsilon^2}{4t^3}\bigl[(2+t)Q+2tS_e\bigr],
\end{align*}
and \(t\le1\) gives the statement.
\end{proof}

The bound is not sharp in its first term: numerically
\(\sup_\ell|\rho|/t^2=0.022\) at \(\varepsilon=0\), attained at
\(\ell=0\), against the proved \(0.24\) (Numerical
result~\ref{bd:num:frozen}).

\begin{corollary}[no equilibrium with constant signal size]\label{bd:cor:noflat}
For no \(q\in(0,1)\) is there a symmetric Markov duopoly equilibrium
whose signal size is a constant \(d\le0.2\).
\end{corollary}
\begin{proof}
By Proposition~\ref{bd:prop:frozen}(e) such an equilibrium has
\(\cD\equiv0\). Let \(\ell_2=2\operatorname{arcosh}\sqrt3=2.2924\), where
\(m=\tfrac1{12}\), \(S_2=0\), \(e^{\ell_2}=5+2\sqrt6\) and
\(S_e=3.6789\); at \(\ell=0\), \(S_2=-\tfrac1{48}\) and \(S_e=4\ln2\). By
Lemma~\ref{bd:lem:F}(d), \(Q(\ell_2)\le109\) and \(Q(0)\le64\). Let
\(t\le0.04\) and \(\varepsilon_1=0.07\,t^4\). Theorem~\ref{bd:thm:B}
gives
\[
\cD(\ell_2;\varepsilon_1)\ge(0.2575-0.2415)\,t^2>0,\qquad
\cD(0;\varepsilon_1)\le-\tfrac t{48}+0.436\,t^2<0 .
\]
By Proposition~\ref{bd:prop:frozen}(d), \(\cD(\ell_2;\varepsilon)=0\)
forces \(\varepsilon<\varepsilon_1\), and then
\(\cD(0;\varepsilon)\le\cD(0;\varepsilon_1)<0\).
\end{proof}

Flatness with \(\omega=0\) is thus impossible for small signal sizes,
and the correction \(\eta\) in \eqref{ba:eq:solv} is forced. Numerically
the same sign pattern holds for every \(d\le2\) tried (Numerical
result~\ref{bd:num:frozen}).

\begin{proposition}[rent of every constant-signal profile]\label{bd:prop:rent}
In any profile of the binary duopoly whose signal size is a constant
\(d>0\), equilibrium or not,
\[
\frac{\Theta}{q}=\frac d2\int_{\R}\frac{\sech(\pi\zeta)}{e^{d^2\gamma(\zeta)}-q}\,d\zeta
=\frac{4\ln2}{d}-\frac d4+\frac{d^3}{96}+r,
\]
\[
-0.0013\,d^7-\varepsilon\Bigl(\frac{Q(0)}{2d^3}+\frac{4\ln2}{d}\Bigr)\le r\le0.0013\,d^7 .
\]
\end{proposition}
\begin{proof}
By (C), \(\Theta/q=\tfrac d2\sum_{k\ge1}q^{k-1}\E\sech^2(\ell_k/2)\), and
the law of \(\ell_k\) depends only on \(d\): under the public measure
\(\ell_k\) is an equal mixture of \(N(\pm kt/2,kt)\), and the
Cameron--Martin formula gives \(\E\sech^2(\ell_k/2)=F(kt,0)\). The sum is
\(U(0)\). At \(q=1\), \eqref{bd:eq:EM} with \(g=F(\cdot,0)\),
\(\int_0^\infty g=8\ln2\), \(g(0)=1\), \(g'(0)=-\tfrac14\),
\(g'''(0)=P_3(1)=-\tfrac5{32}\) and \(\int|g''''|\le4\alpha_4\) gives the
expansion with \(|r|\le\tfrac{d^7}{1440}(\tfrac5{32}+\tfrac{13}8)\). The
discount lowers the sum by at most
\(\tfrac d2\varepsilon\sum_kk\,F(kt,0)\le\tfrac{d\varepsilon}{2t^2}[Q(0)+2tS_e(0)]\),
by the first-order form of the Euler--Maclaurin formula.
\end{proof}

The information bound \(\Theta\le4q\ln2/d\) of
Corollary~\ref{ba:thm:bound} is therefore attained up to the explicit
deficit \(d/4-d^3/96\) whenever \(\varepsilon\ll d^4\).

\begin{corollary}[frozen power law]\label{bd:cor:frozenlaw}
Let \(I_h=\int_0^\infty h=4.2065\), \(I_e=\int_0^\infty hS_e=20.2495\),
\(b_0=-\int_0^\infty hS_2=\tfrac{13}{1056}B(\tfrac43,\tfrac12)=0.0207141\)
and \(\lambda=b_0/I_e=1.022943\times10^{-3}\), the constant of Formal
result~\ref{ba:res:main}. For \(d\le0.14\) the weighted defect
\(\Lambda_h(d,\varepsilon)=\int_0^\infty h\,\cD(\ell;\varepsilon)\,d\ell\)
has exactly one zero \(\varepsilon^*(d)\) in \([0,1)\), and
\[
\Bigl|\frac{\varepsilon^*(d)}{d^6}-\lambda\Bigr|\le0.0502\,d^2 .
\]
For \(d\le0.1\) the rent of the frozen profile at
\(\varepsilon=\varepsilon^*(d)\) satisfies
\[
\Bigl|\frac{\Theta}{K\,\varepsilon^{-1/6}}-1\Bigr|\le12\,d^2,\qquad K=4\ln2\,\lambda^{1/6}=0.88009 ,
\]
so that along the frozen family
\(\Theta=K\varepsilon^{-1/6}\bigl(1+O(\varepsilon^{1/3})\bigr)\). The
numerical constants \(0.0502\) and \(12\) rest on the values of \(I_h\),
\(I_e\) and of \(I_Q=\int_0^\infty hQ\le382.3\), which are evaluated by
numerical quadrature; the existence and uniqueness of the zero and the
orders of the two error terms do not.
\end{corollary}
\begin{proof}
The integral converges by Theorem~\ref{bd:thm:B} and
Lemma~\ref{bd:lem:F}(d), and \(\Lambda_h\) is strictly increasing in
\(\varepsilon\) by Proposition~\ref{bd:prop:frozen}(d). Write
\(\varepsilon=\lambda't^3\). By Theorem~\ref{bd:thm:B},
\(\Lambda_h=t\,(\lambda'I_e-b_0)+\int h\rho\) with
\[
\Bigl|\int_0^\infty h\rho\Bigr|\le t^2\bigl[0.24\,I_h+0.575\,\lambda'I_h+0.01\,\lambda't^3I_e+\tfrac14\lambda'^2t\,(3I_Q+2I_e)\bigr].
\]
At \(\lambda'=2\lambda\) and \(t\le0.02\) the bracket is at most
\(1.016\), so \(\Lambda_h\ge t\,b_0-1.016\,t^2>0\), and
\(\Lambda_h\le-t\,b_0+0.24\,I_ht^2<0\) at \(\varepsilon=0\). So the zero
has \(0<\lambda'<2\lambda\), and
\(|\lambda'-\lambda|\le1.016\,t/I_e\le0.0502\,t\). For the second claim
let \(d\le0.1\). Then \(\varepsilon=\lambda'd^6\) with
\(|\lambda'/\lambda-1|\le49.1\,d^2\le0.491\), so
\(1-10.7\,d^2\le(\lambda'/\lambda)^{1/6}\le1+8.2\,d^2\). By
Proposition~\ref{bd:prop:rent} with \(Q(0)\le64\) and
\(\varepsilon\le2\lambda d^6\),
\(1-0.1\,d^2\le\Theta d/(4\ln2)\le1\). Since
\(\Theta/(K\varepsilon^{-1/6})=(\lambda'/\lambda)^{1/6}\,\Theta d/(4\ln2)\),
the ratio lies in \([1-10.9\,d^2,\,1+8.2\,d^2]\), which is inside the
stated bound.
\end{proof}

The constants \(0.0502\) and \(12\) inherit the crude \(0.24\) of
Theorem~\ref{bd:thm:B}. Numerically
\((\varepsilon^*/d^6-\lambda)/d^2\) is about \(-2.6\times10^{-4}\) and
\(\Theta\varepsilon^{1/6}/K-1\) is about \(-0.13\,d^2\) (Numerical
result~\ref{bd:num:frozen}). The weight \(h\) is the one for which
\(\int_0^\infty h\,M\eta=0\) in \eqref{ba:eq:solv} for every even
\(\eta\) with \(h\eta'\to0\). For any other positive weight \(w\) with
\(\int_0^\infty wS_2<0\) and \(\int_0^\infty w\,(1+Q)<\infty\) the same
argument gives a zero of the form \(\lambda_wd^6(1+O(d^2))\): the
exponent \(1/6\) of the frozen family does not depend on the weight, and
only the constant does. The corollary therefore identifies \(\lambda\)
and \(K\) as constants of the frozen family for the weight \(h\). That an
equilibrium selects this weight is the content of the formal expansion
and of the next subsection.

\subsection{From the frozen profile to an equilibrium}\label{bd:sec:lr}

Let a symmetric Markov duopoly equilibrium at \(\varepsilon\) have
\(d\in C^2\) and \(d(0)\le1\). Put \(\bar d=d(0)\), \(t=\bar d^{\,2}\),
\(\lambda'=\varepsilon/\bar d^{\,6}\) and \(\eta=(d/\bar d-1)/t\). Let
\(\cD\) be the normalized defect of the frozen profile with signal size
\(\bar d\). For \(L>0\) define the \emph{linear-response error}
\[
\kappa_L:=\sup_{0\le\ell\le L}\Bigl|\frac{\cD(\ell)}{t}-(M\eta)(\ell)\Bigr| .
\]
The formal expansion of Section~\ref{mod:ba} asserts \(\kappa_L=O(t)\)
for slowly varying equilibria: the defect of the equilibrium vanishes,
the defect of the frozen profile does not, and to leading order the
difference is the local operator \(M\) applied to the correction.

\begin{proposition}[reduction to a linear-response bound]\label{bd:prop:reduction}
With the notation above, \(I^L_g=\int_0^Lh\,g\) and
\(\lambda_L=-I^L_{S_2}/I^L_{S_e}\),
\[
\bigl|\lambda'-\lambda_L\bigr|\ \le\ \frac{1}{I^L_{S_e}}\Bigl[\tfrac38\,h(L)\,|\eta'(L)|+\kappa_L\,I^L_1+\frac1t\int_0^Lh\,|\rho|\Bigr],
\]
where \(\rho\) is bounded by Theorem~\ref{bd:thm:B}. If moreover
\(d(\ell)\ge d(0)\) for all \(\ell\), then
\[
\Theta_2\ \le\ \frac{4q\ln2}{d(0)}=4q\ln2\,(\lambda')^{1/6}\,\varepsilon^{-1/6} .
\]
Consequently, along a family of equilibria with \(d\in C^2\),
\(d(0)\to0\), \(d\ge d(0)\), \(\varepsilon/d(0)^4\to0\), and
\(\kappa_L\to0\), \(h(L)\eta'(L)\to0\) for some
\(L=L(\varepsilon)\to\infty\), one has \(\varepsilon/d(0)^6\to\lambda\)
and \(\limsup\Theta_2\,\varepsilon^{1/6}\le K=0.88009\).
\end{proposition}
\begin{proof}
On \([0,L]\), Theorem~\ref{bd:thm:B} and the definition of \(\kappa_L\)
give \(|S_2+\lambda'S_e+\rho/t-M\eta|\le\kappa_L\). Multiply by \(h\) and
integrate. Since \((h\eta')'=-\tfrac83hM\eta\) and \(\eta'(0)=0\) (\(d\)
is even), \(\int_0^LhM\eta=-\tfrac38h(L)\eta'(L)\). The bound on
\(\Theta_2\) is Corollary~\ref{ba:thm:bound} with \(d_*=d(0)\). For the
last statement, \(\lambda_L\to\lambda\), \(I^L_{S_e}\to I_e\), and
\[
\frac1t\int_0^Lh|\rho|\le0.24\,I_ht+0.575\,I_h\,(\lambda't)+0.01\,I_e\,(\lambda't)\,t^3+\tfrac14(3I_Q+2I_e)\,(\lambda't)^2,
\]
which tends to zero because \(t\to0\) and
\(\lambda't=\varepsilon/d(0)^4\to0\). The displayed inequality then gives
\(\lambda'\to\lambda\).
\end{proof}

The proposition is an implication. Its hypothesis, a bound
\(\kappa_L\to0\) together with \(h(L)\eta'(L)\to0\) for an arbitrary
equilibrium, is open. It is a regularity statement: it compares the
exact first-order conditions, in which the heat semigroup at the local
time \(d(\ell)^2\) acts on the equilibrium values, with their Taylor
polynomials, and it needs bounds on several derivatives of \(d\) and of
the value. Such bounds do not follow from the local optimality
conditions, which is the obstruction already met for hypotheses (B) and
(F) in Section~\ref{br:sec:open}. A matching lower bound
\(\Theta_2\ge(K-o(1))\varepsilon^{-1/6}\) would need, in addition, an
upper bound on \(d\) away from the prior, for which
Lemma~\ref{bd:lem:sell} gives
\(\Theta_2/q\ge(4\ln2/d_-)(1-\delta-1.9e^{-\theta}-\vartheta)\) under its
hypotheses.

\subsection{Numerical verification}\label{bd:sec:num}

A numerical check in the companion repository runs 43 tests of the
statements of this section, all of which pass. It covers the polynomial
identities of Lemma~\ref{bd:lem:F} and of the proof of
Theorem~\ref{bd:thm:B} in exact rational arithmetic, including
\(c^3/24-c^5/8=4cS_2\) and the constants \(\alpha_k\); the elementary
inequalities of Lemma~\ref{bd:lem:sell}, its one-step inequality for 300
random monotone majorants with 20 states each, and the exit bound by
simulation; and the items of the two numerical results below. The
constants of Lemma~\ref{bd:lem:sell}, Theorem~\ref{bd:thm:A},
Corollaries~\ref{bd:cor:A}, \ref{bd:cor:noflat}
and~\ref{bd:cor:frozenlaw}, the identity \(\int_0^\infty F\,ds=2cS_e\) and
the bounds of Lemma~\ref{bd:lem:F}(d) were recomputed independently.

\begin{numresult}[the frozen family]\label{bd:num:frozen}
(A) The Fourier formula for \(\cD\) agrees with an independent
computation in the original variables: the frozen profile is followed,
the value equation is solved as a linear system on a grid in \(\ell\),
and the first-order condition is evaluated in Stein form;
\(\partial_Y(\text{payoff})/(2d^2p)\) and \(\cD\) agree to
\(3\times10^{-12}\) at \((d,q)=(0.5,0.9)\) and \((0.4,0.97)\). (B) Over
\(58\) pairs \((d,\varepsilon)\) with \(0.02\le d\le1\) and
\(0\le\varepsilon/d^6\le100\) and \(54\) beliefs up to \(|\ell|=35\) the
ratio of \(|\rho|\) to the bound of Theorem~\ref{bd:thm:B} is at most
\(0.90\); at \(\varepsilon=0\), \(\sup_\ell|\rho|/t^2=0.022\).
\(Q(0)=35.340\), \(Q(\ell_2)=52.111\), and
\(Q(\ell)\le4(|\ell|+3)^2\) holds on the grid. (C) The argument of
Corollary~\ref{bd:cor:noflat} goes through numerically up to
\(d=0.2216\); for \(d=0.2,\ 0.5,\ 1,\ 1.5,\ 2\) the value \(\cD(0)\) at
the root of \(\cD(\ell_2)=0\) is negative. (D) The zero of the weighted
defect and the rent of the frozen profile there:
\begin{center}\small
\begin{tabular}{lrrrr}
\toprule
\(d\) & \(\varepsilon^*(d)\) & \(\varepsilon^*/d^6\) & \(\Theta\,\varepsilon^{1/6}\) & \(\Theta d/(4\ln2)\)\\
\midrule
0.50 & \(1.5073\times10^{-5}\) & \(0.96469\times10^{-3}\) & 0.85176 & 0.97731\\
0.35 & \(1.8251\times10^{-6}\) & \(0.99285\times10^{-3}\) & 0.86601 & 0.98892\\
0.25 & \(2.4589\times10^{-7}\) & \(1.00718\times10^{-3}\) & 0.87286 & 0.99435\\
0.15 & \(1.1586\times10^{-8}\) & \(1.01717\times10^{-3}\) & 0.87748 & 0.99797\\
0.10 & \(1.0204\times10^{-9}\) & \(1.02036\times10^{-3}\) & 0.87893 & 0.99910\\
\midrule
limit & & \(1.02294\times10^{-3}\) & 0.88009 & 1\\
\bottomrule
\end{tabular}
\end{center}
\end{numresult}

\begin{numresult}[hypotheses and linear response on the computed branch]\label{bd:num:branch}
The symmetric duopoly equilibrium is computed by Newton iteration and
continuation from \(q=0\) (grid \(|\ell|\le36\), spacing \(0.1\)) down to
\(\varepsilon=10^{-8}\). With the windows \(L=\ln(1/\varepsilon)+6\) and
\(L_1=\tfrac13\ln(1/\varepsilon)+3\), and with the running maximum of
\(d\) as majorant \(D\):
\begin{center}\small
\begin{tabular}{lrrrrrrr}
\toprule
\(\varepsilon\) & \(\Theta_2\) & \(d(0)\) & \(\varepsilon/d(0)^6\) & \(A_1\) & \(\vartheta\,\varepsilon^{-1/3}\) & \(\omega\,\varepsilon^{-1/3}\) & \(\kappa_8\)\\
\midrule
\(10^{-3}\) & 2.6618 & 0.9325 & \(1.521\times10^{-3}\) & 0.0005 & 0.434 & 1.79 & \(6.8\times10^{-3}\)\\
\(10^{-4}\) & 4.0374 & 0.6507 & \(1.318\times10^{-3}\) & 0.0056 & 0.527 & 2.57 & \(4.2\times10^{-3}\)\\
\(10^{-5}\) & 5.9878 & 0.4511 & \(1.187\times10^{-3}\) & 0.0046 & 0.591 & 3.45 & \(2.4\times10^{-3}\)\\
\(10^{-6}\) & 8.8099 & 0.3108 & \(1.109\times10^{-3}\) & 0.0029 & 0.630 & 4.37 & \(1.2\times10^{-3}\)\\
\(10^{-7}\) & 12.9316 & 0.2131 & \(1.066\times10^{-3}\) & 0.0016 & 0.653 & 5.22 & \(6.2\times10^{-4}\)\\
\(10^{-8}\) & 18.9736 & 0.1457 & \(1.044\times10^{-3}\) & 0.0008 & 0.664 & 6.16 & \(3.0\times10^{-4}\)\\
\bottomrule
\end{tabular}
\end{center}
Here \(A_1=\max(0,-\min a)/d_+\) on \([-1,L_1-1]\), \(\omega\) is the
flatness \(d_+/d_--1\) of hypothesis \textup{(F)} on \(|\ell|\le L_1\),
and \(\kappa_8\) is the linear-response error on \(|\ell|\le8\), with
derivatives of \(\eta\) by central differences. (A) The lower bound of
Lemma~\ref{bd:lem:sell} holds at every grid point of \([-1,L_1-1]\), and
Theorem~\ref{bd:thm:A} and Corollary~\ref{bd:cor:A} hold at every
\(\varepsilon\) of the table. (B) The hypotheses of
Corollary~\ref{bd:cor:A} hold with \(A_1\le0.006\),
\(d_+/d_-\le1.14\) and \(\varpi\le0.67\). The flatness
\(\omega\,\varepsilon^{-1/3}\) of hypothesis \textup{(F)} on the same
window grows like \(0.07\,L_1^2\), so the weighted defect is what makes
a rate without a logarithm available. (C) \(d\) is increasing in
\(|\ell|\), and \(\kappa_8\) falls from \(6.8\times10^{-3}\) to
\(3.0\times10^{-4}\), with ratios between successive decades tending to
the ratio of \(d(0)^2\) (\(0.48\) against \(0.47\)); thus
\(\kappa_8\approx0.014\,d(0)^2\), in agreement with the expansion. (D)
Bound (ii) of Theorem~\ref{bd:thm:A} exceeds the model-free ceiling
\(0.7071\) at every \(\varepsilon\) of the table (it is \(0.86\) at
\(\varepsilon=10^{-8}\), against \(x=0.0019\)); the bound of
Corollary~\ref{bd:cor:A} is \(1689\) against \(\Theta_2=18.97\) at
\(\varepsilon=10^{-8}\). (E) The a priori bound obtained by taking the
worse of (i) and (ii) over all admissible signal sizes has local
exponent \(0.167\) in \(x=\Theta_2\sqrt\varepsilon\), that is
\(\Theta_2\le C\varepsilon^{-1/3}\).
\end{numresult}

The last digits of \(\Theta_2\) and \(d(0)\) in the table can differ by
one unit from Table~\ref{br:tab:num} and Numerical
result~\ref{ba:num:branch}, which use other grids. As in
Section~\ref{br:sec:num}, bound (i) is the quantitative one at the
discounts that can be computed; the content of Corollary~\ref{bd:cor:A}
is the exponent.

\subsection{What is not proved}\label{bd:sec:open}

\textit{Existence.} Existence of the symmetric Markov duopoly
equilibrium is not proved for any \(q>0\). Theorem~\ref{bd:thm:A} and
Corollary~\ref{bd:cor:A} are statements about every equilibrium that
satisfies \textup{(B\(_+\))} and the weighted flatness condition, and
neither hypothesis is derived. They are verified on one numerically
computed branch.

\textit{The exponent \(1/6\) for equilibria.} Theorem~\ref{bd:thm:B} and
its corollaries concern the constant-signal profile, which is not an
equilibrium for \(d\le0.2\) (Corollary~\ref{bd:cor:noflat}). They prove
the two coefficient functions \(S_2\) and \(S_e\), the cancellation of
the first two orders, and the scaling \(\varepsilon\asymp d^6\) of the
frozen balance with the constants \(\lambda\) and \(K\). They do not
prove the equilibrium exponent. Of Formal result~\ref{ba:res:main} the
following remain formal: the operator \(M\) on the left of
\eqref{ba:eq:solv}, which describes the response of the first-order
conditions to a non-constant signal size; the selection of the weight
\(h\) by the solvability argument; and with them the statements
\(d\simeq(\varepsilon/\lambda)^{1/6}\) and
\(\Theta_2\simeq K\varepsilon^{-1/6}\) for an equilibrium. The missing
step is the linear-response bound of
Proposition~\ref{bd:prop:reduction}, which is numerical, together with
existence. A matching lower bound on \(\Theta_2\) is also open.

\textit{Constants.} The first term \(0.24\,t^2\) of the remainder is
about ten times the observed size. Computing the coefficient of \(t^2\)
exactly, by one more step of the same algebra, would reduce the
constants in Corollaries~\ref{bd:cor:noflat}
and~\ref{bd:cor:frozenlaw}. The constants of
Corollary~\ref{bd:cor:frozenlaw} use quadrature values of three explicit
integrals and are not interval-certified.

\textit{Relation to the literature.} No search of the literature for the
formulas of the constant-signal profile was made, and no priority is
claimed for them.
\par\endgroup

% ===== module be: exact discrete one-insider equilibria for a binary value =====
\begingroup
\providecommand{\E}{}\renewcommand{\E}{\mathbb E}
\providecommand{\R}{}\renewcommand{\R}{\mathbb R}
\providecommand{\sech}{}\renewcommand{\sech}{\operatorname{sech}}
\providecommand{\lgs}{}\renewcommand{\lgs}{\varsigma}
\providecommand{\cP}{}\renewcommand{\cP}{\mathcal P}

\section[Exact discrete one-insider equilibria for a binary value]{Exact discrete one-insider equilibria for a binary value: one and two auctions, stability, and the backward-induction obstruction}\label{be:sec:exact}

\noindent
Section~\ref{mod:n1} constructs exact-pricing \(\varepsilon\)-equilibria
with \(\varepsilon=O(\Delta)\) for one insider and every law of finite
variance, while leaving exact (\(\varepsilon=0\)) discrete equilibria
open beyond a single auction at the symmetric prior
(Proposition~\ref{bl:prop:binary}). For a general non-Gaussian value the
public state is an entire posterior distribution. For the binary value
\(v\in\{-1,+1\}\) the public state is a single scalar, the posterior
log-likelihood ratio \(\ell\), so backward induction can be analysed
directly at fixed \(\Delta>0\). This section proves three results and
isolates the two obstructions that halt the induction at three or more
auctions. First, the last auction has a unique pure equilibrium at every
public belief \(\ell\in\R\), characterized by one scalar root equation in
heat-kernel form, and each type's order is globally optimal over all real
orders (Theorem~\ref{be:thm:last}). Second, a stage game with a
continuous continuation value of at most exponential growth and a finite
position limit \(K\) has an equilibrium, possibly mixed
(Theorem~\ref{be:thm:stage}); combined with Theorem~\ref{be:thm:last},
this yields an exact equilibrium of the two-auction game with a position
limit in the first auction only and unrestricted orders in the second
(Theorem~\ref{be:thm:two}). Third, approximate equilibria with exact
Bayesian pricing are closed in the stage game
(Proposition~\ref{be:prop:closed}), converge to the unique pure
equilibrium at the sharp rate \(\sqrt\varepsilon\) in the last auction
(Proposition~\ref{be:prop:sqrt}), and remain closed in the \(T\)-auction
game under locally uniform convergence of continuous pure Markov profiles
(Proposition~\ref{be:prop:strong}). For three or more auctions and for
the infinite horizon, existence is not proved: the Bayesian pricing map
fails to be continuous in the weak topology on dynamic strategies
(Proposition~\ref{be:prop:weak}), and backward induction requires a
continuous selection of stage equilibria, which fails to be automatic
near pooling profiles at extreme beliefs
(Proposition~\ref{be:prop:meas}, Remark~\ref{be:rem:obst}).

\subsection{Setting and stage game}\label{be:sec:setting}

The value is \(v\in\{-1,+1\}\), known to one insider. Auctions are
indexed by the number \(k\) of auctions remaining,
\(k=T,T-1,\dots,1\). In each auction the insider submits an order, noise
traders submit \(sZ\) with \(Z\sim N(0,1)\) independent of everything
else, and the market maker observes the total flow. Orders and flows are
measured in units of \(s\), so the flow is \(y=Y+Z\) when the insider
orders \(Y\). The price set in each auction is the conditional
expectation of \(v\) given all flows up to and including that auction.
Payoffs of subsequent auctions are discounted by \(q\in(0,1]\) per
auction; under an exponential deadline of rate \(\nu\) and auction
interval \(\Delta\), \(q=e^{-\nu\Delta}\) and \(s=\sigma\sqrt\Delta\),
with all profits in units of \(s\).

The public state before an auction is the log-likelihood ratio
\(\ell=\ln\frac{\Pr(v=+1\mid\text{past flows})}{\Pr(v=-1\mid\text{past flows})}\).
Write
\[
\begin{gathered}
\lgs(x)=\frac1{1+e^{-x}},\qquad \bar\lgs=1-\lgs,\qquad c(x)=\sech\frac x2,\\
p(x)=1-\tanh\frac x2=2\bar\lgs(x),\qquad
\tilde p(x)=1+\tanh\frac x2=2\lgs(x) .
\end{gathered}
\]
At belief \(x\) the price is \(\tanh(x/2)\); \(p\) is the mispricing seen
by type \(+1\) and \(\tilde p\) the mispricing seen by type \(-1\). Note
\(p\tilde p=c^2\) and \(\sech^2(x/2)=4\lgs\bar\lgs\).

\begin{definition}[stage game]\label{be:def:stage}
Fix a belief \(\ell\), measurable continuation values
\(w^+,w^-:\R\to[0,\infty)\) and a position limit \(K\in(0,\infty]\). A
\emph{profile} is a pair \(\mu=(\mu^+,\mu^-)\) of probability measures on
\([-K,K]\) (on \(\R\) with compact support if \(K=\infty\)): type \(\pm1\)
draws her order from \(\mu^\pm\). With \(\varphi\) the standard normal
density and \(f^\pm_\mu=\varphi*\mu^\pm\), Bayes' rule gives the belief
after flow \(y\),
\[
L_\mu(y)=\ell+\ln\frac{f^+_\mu(y)}{f^-_\mu(y)} .
\]
The payoffs of an order \(Y\) against the profile \(\mu\) are
\begin{align*}
u^+(Y;\mu)&=Y\,\E\,p\bigl(L_\mu(Y+Z)\bigr)+\E\,w^+\bigl(L_\mu(Y+Z)\bigr),\\
u^-(Y;\mu)&=-Y\,\E\,\tilde p\bigl(L_\mu(Y+Z)\bigr)+\E\,w^-\bigl(L_\mu(Y+Z)\bigr).
\end{align*}
The profile is an \emph{equilibrium} of the stage game
\(\Gamma_K(\ell;w^+,w^-)\) if \(\mu^\pm\) is carried by the set of
maximizers of \(u^\pm(\cdot\,;\mu)\) over \([-K,K]\), and an
\(\varepsilon\)-equilibrium if \(\mu^\pm\) is carried by the set where
\(u^\pm(\cdot\,;\mu)\ge\sup_{[-K,K]} u^\pm(\cdot\,;\mu)-\varepsilon\).
\end{definition}

The price is exactly Bayesian in every profile by construction; only the
insider's optimality can fail. A profile is \emph{pure} if
\(\mu^+=\delta_a\), \(\mu^-=\delta_b\). Then, with \(d=a-b\) and
\(m=(a+b)/2\),
\begin{equation}\label{be:eq:pureL}
L_\mu(y)=\ell+d\,(y-m),\qquad\text{so under type }\pm1\text{ in equilibrium }\
L=\ell\pm\tfrac{d^2}2+dZ .
\end{equation}

\begin{lemma}\label{be:lem:dpos}
In a pure equilibrium with \(K=\infty\), \(d>0\).
\end{lemma}
\begin{proof}
If \(d=0\) the belief does not move and \(u^+(Y)=Yp(\ell)+w^+(\ell)\) is
unbounded. If \(d<0\), then \(L_\mu(Y+Z)\to-\infty\) in probability as
\(Y\to\infty\), so \(\E p\to2\) and \(u^+(Y)\ge Y\,\E p\) is unbounded
because \(w^+\ge0\).
\end{proof}

\subsection{The last auction at an arbitrary belief}\label{be:sec:last}

Here \(w^\pm=0\) and \(K=\infty\). At the symmetric prior \(\ell=0\) this
is the one-auction case of Proposition~\ref{bl:prop:binary} with
\(a=-b=1\). For \(\ell\ne0\) the two types are asymmetric.

Let \(u(t,x)=\E\,c(x+\sqrt t\,Z)\) be the solution of the heat equation
\(u_t=\tfrac12u_{xx}\) with initial value \(c=\sech(\cdot/2)\), and put
\[
\rho(t,x)=-\frac{u_x(t,x)}{u(t,x)}
=\frac12\,\frac{\E\bigl[c(X)\tanh(X/2)\bigr]}{\E\,c(X)},\qquad X=x+\sqrt t\,Z .
\]

\begin{lemma}[properties of \(\rho\)]\label{be:lem:rho}
\textup{(a)} \(|\rho|<\tfrac12\), \(\rho(t,\cdot)\) is odd and
nondecreasing, and \(\rho(0,x)=\tfrac12\tanh(x/2)\).
\textup{(b)} For \(x>0\) the map \(t\mapsto\rho(t,x)\) is nonincreasing
on \([0,\infty)\); hence \(|\rho(t,x)|\le\tfrac12\tanh(|x|/2)\) for all
\(t\ge0\).
\end{lemma}
\begin{proof}
(a) The second expression gives \(|\rho|<\tfrac12\) because
\(|\tanh|<1\). Oddness follows from the evenness of \(c\). The function
\(c\) is log-concave, \((\ln c)''=-\tfrac14\sech^2(x/2)\), and a Gaussian
average of translates of a log-concave function is log-concave by
Pr\'ekopa's theorem, so \(-\partial_x\ln u\) is nondecreasing.

(b) For every integer \(j\ge0\), \(c^{(j)}(x)=P_j(\tanh(x/2))\,c(x)\) for
a polynomial \(P_j\), so \(|c^{(j)}(x)|\le C_j c(x)\) uniformly on \(\R\).
Differentiating under the expectation therefore gives
\(|\partial_x^ju(t,x)|/u(t,x)\le C_j\) uniformly on \([0,\infty)\times\R\)
for every \(j\), so \(\rho\), its spatial derivatives and
\(z=\rho_t\) are bounded and continuous on \([0,\infty)\times\R\) up to
\(t=0\). With \(\psi=\ln u\), \(\psi_t=\tfrac12(\psi_{xx}+\psi_x^2)\),
hence
\[
\rho_t=\tfrac12\rho_{xx}-\rho\,\rho_x ,
\]
and \(z=\rho_t\) solves the linear parabolic equation
\(z_t=\tfrac12z_{xx}-\rho\,z_x-\rho_x\,z\) with bounded smooth
coefficients. On the half-line \(x\ge0\): \(z(t,0)=0\) because \(\rho\)
is odd, and
\(z(0,x)=\tfrac12\rho_0''-\rho_0\rho_0'=-\tfrac14\sech^2(x/2)\tanh(x/2)\le0\)
for \(\rho_0=\tfrac12\tanh(\cdot/2)\). Because \(\rho_x\ge0\) by part~(a),
the zero-order coefficient \(-\rho_x\le0\) is nonpositive, so the
Feynman--Kac functional killed upon hitting \(x=0\) (where \(z=0\)) has
discount factor \(\exp(-\int_0^{t\wedge\tau_0}\rho_x\,ds)\le1\) and is
uniformly bounded. Since \(z(0,\cdot)\le0\) on \([0,\infty)\), the
Feynman--Kac representation gives \(z(t,x)\le0\) for all \(t\ge0\) and
\(x\ge0\).
\end{proof}

\begin{theorem}[the last auction]\label{be:thm:last}
Fix \(\ell\in\R\).
\begin{enumerate}
\item[\textup{(i)}] The equation
\begin{equation}\label{be:eq:tstar}
t\,\bigl(1-4\rho(t,\ell)^2\bigr)=4
\end{equation}
has exactly one root \(t^*(\ell)>0\). It is even and smooth in \(\ell\),
and \(4\le t^*(\ell)\le4\cosh^2(\ell/2)\), with \(t^*=4\) only at
\(\ell=0\).
\item[\textup{(ii)}] The last auction has exactly one pure equilibrium.
With \(d=\sqrt{t^*(\ell)}\) and \(\rho=\rho(t^*(\ell),\ell)\),
\begin{equation}\label{be:eq:ab}
a(\ell)=\frac1{d\,(\tfrac12+\rho)}>0,\qquad
b(\ell)=-\frac1{d\,(\tfrac12-\rho)}<0,\qquad a-b=d .
\end{equation}
Each type's order is her unique best response among all real orders.
\item[\textup{(iii)}] The values are \(W^-(\ell)=W^+(-\ell)\) and
\begin{equation}\label{be:eq:W}
W^+(\ell)=\frac{e^{-\ell/2-t^*/8}\,u(t^*,\ell)}{d\,(\tfrac12+\rho)} ,
\end{equation}
continuous in \(\ell\), with \(0<W^\pm(\ell)\le2d\le4\cosh(\ell/2)\), and
\(b(\ell)=-a(-\ell)\).
\end{enumerate}
\end{theorem}
\begin{proof}
\emph{Best responses.} Let \((a,b)\) be a pure profile with \(d>0\)
(Lemma~\ref{be:lem:dpos}). By \eqref{be:eq:pureL} type \(+1\) earns
\(Y\,G(Y)\) with \(G(Y)=\E\,p(\ell+d(Y-m)+dZ)\). The function
\(p(x)=2/(1+e^x)\) is log-concave, so \(G\) is log-concave and positive,
and \(\ln Y+\ln G(Y)\) is strictly concave on \(Y>0\). For \(Y\le0\) the
payoff is nonpositive. Hence the best response is unique, positive, and
characterized by \(G(Y)+YG'(Y)=0\). The same holds for type \(-1\) with
payoff \(-Y\tilde G(Y)\), \(\tilde G(Y)=\E\,\tilde p(\ell+d(Y-m)+dZ)\),
on \(Y<0\).

\emph{The first-order system.} Let \(L^\pm=\ell\pm t/2+dZ\), \(t=d^2\).
At \(Y=a\) and \(Y=b\) the conditions read
\[
a=\frac{2\,\E\,p(L^+)}{d\,\E\sech^2(L^+/2)}=\frac{\alpha}{d\,(\alpha-\beta)},\qquad
b=-\frac{2\,\E\,\tilde p(L^-)}{d\,\E\sech^2(L^-/2)},
\]
where \(\alpha=\E\,\bar\lgs(L^+)\) and \(\beta=\E\,\bar\lgs(L^+)^2\);
here \(p=2\bar\lgs\) and \(\sech^2(\cdot/2)=4\lgs\bar\lgs\) were used.
By the change of measure
\(\E\,g(L^-)=e^{\ell}\,\E[e^{-L^+}g(L^+)]\) and \(\lgs(x)e^{-x}=\bar\lgs(x)\),
one has \(\E\lgs(L^-)=e^\ell\alpha\),
\(\E[\lgs\bar\lgs(L^-)]=e^\ell\beta\) and \(b=-\alpha/(d\beta)\). With
\(r=\beta/\alpha\in(0,1)\) the two conditions are \(a=1/(d(1-r))\),
\(b=-1/(dr)\), and the consistency requirement \(a-b=d\) is
\begin{equation}\label{be:eq:r}
t\,r\,(1-r)=1 .
\end{equation}

\emph{Heat form.} By the Cameron--Martin formula
\(\E[e^{-L^+/2}g(L^+)]=e^{-\ell/2-t/8}\,\E\,g(\ell+dZ)\). Since
\(\bar\lgs(x)=\tfrac12e^{-x/2}c(x)\) and
\(\bar\lgs(x)^2=\tfrac14e^{-x/2}c(x)(1-\tanh(x/2))\),
\[
\alpha=\tfrac12e^{-\ell/2-t/8}\,u(t,\ell),\qquad
\beta=\tfrac14e^{-\ell/2-t/8}\,\bigl(u+2u_x\bigr)(t,\ell),\qquad
r=\tfrac12-\rho(t,\ell),
\]
where \(\E[c(X)\tanh(X/2)]=-2u_x\) was used. So \eqref{be:eq:r} is
\eqref{be:eq:tstar}, and \eqref{be:eq:ab} follows.

\emph{Existence and uniqueness of the root.} Let
\(g(t)=t(1-4\rho(t,\ell)^2)\). By Lemma~\ref{be:lem:rho}, \(\rho^2\) is
nonincreasing in \(t\) and less than \(\tfrac14\), so \(g\) is continuous
and strictly increasing with \(g'\ge1-4\rho^2>0\), \(g(0)=0\), and
\(g(t)\ge t\,\sech^2(\ell/2)\). Hence there is exactly one root, it is at
most \(4\cosh^2(\ell/2)\), it is at least \(4\) because \(g(t)\le t\),
and it is smooth in \(\ell\) by the implicit function theorem. Equality
\(t^*=4\) requires \(\rho=0\), that is \(\ell=0\). By the first two steps
a pure profile is an equilibrium if and only if \(d>0\) and
\eqref{be:eq:tstar}, \eqref{be:eq:ab} hold, which proves (i) and (ii).

\emph{Values.} \(W^+=a\,\E\,p(L^+)=2a\alpha\), which is \eqref{be:eq:W};
it is at most \(2a\). From \eqref{be:eq:r}, \(a=1/(d(1-r))=d\,r\le d\).
The symmetry statements follow from the invariance of the game under
\((v,\ell,Y)\mapsto(-v,-\ell,-Y)\) and uniqueness.
\end{proof}

\begin{remark}[shape]\label{be:rem:shape}
At \(\ell=0\): \(d=2\), \(a=1\), \(W^\pm=e^{-1/2}\,\E\sech Z=0.4496\),
matching the one-auction value at the symmetric prior. For \(\ell>0\) the
market leans towards \(+1\); type \(+1\) trades less than \(1\) and type
\(-1\), whose information is worth more, trades more. Numerically
(Section~\ref{be:sec:num}) \(d\) grows like \(\sqrt{|\ell|}\): the ratio
\(t^*/|\ell|\) is \(1.33,\ 1.42,\ 1.52,\ 1.62\) at
\(|\ell|=20,40,80,160\), and the value of the mispriced type is \(1.7\)
to \(1.9\) times \(d\) on that range. Continuation values in a longer
game are therefore unbounded in the belief, which motivates the
exponential growth condition below. Mixed equilibria of the last auction
are not excluded by Theorem~\ref{be:thm:last}.
\end{remark}

\begin{proposition}[regularity]\label{be:prop:reg}
Let \(\Psi(a,b)=(\Psi^+,\Psi^-)\) be the first-order residuals of the two
types at their own conjectured orders,
\(\Psi^+=\partial_Yu^+(a;\delta_a,\delta_b)\),
\(\Psi^-=\partial_Yu^-(b;\delta_a,\delta_b)\). At the equilibrium of
Theorem~\ref{be:thm:last},
\[
\det D\Psi\ \ge\ 2\,S\,\tilde S\ >0,\qquad
S=\tfrac d2\,\E\sech^2(L^+/2),\quad\tilde S=\tfrac d2\,\E\sech^2(L^-/2).
\]
\end{proposition}
\begin{proof}
\(\Psi^+=A(d)-a\,S(d)\) and \(\Psi^-=-\tilde A(d)-b\,\tilde S(d)\), where
\(A=\E p(L^+)\), \(\tilde A=\E\tilde p(L^-)\) and \(S,\tilde S\) depend
on \((a,b)\) only through \(d\). A direct computation gives
\(\det D\Psi=S\tilde S\,h'(d)\) at a zero of \(\Psi\), where
\(h(d)=d-A/S-\tilde A/\tilde S\). By the proof of
Theorem~\ref{be:thm:last},
\(h(d)=d^{-1}\bigl(t-(\tfrac14-\rho(t,\ell)^2)^{-1}\bigr)\) with
\(t=d^2\), and the bracket vanishes at \(t^*\) with \(t\)-derivative at
least \(1\) because \(\rho^2\) is nonincreasing in \(t\). Hence
\(h'(d)\ge d^{-1}\cdot2d=2\).
\end{proof}

\subsection{Stage games with continuation values and the two-auction game}\label{be:sec:stage}

\begin{theorem}[stage equilibrium with a position limit]\label{be:thm:stage}
Let \(K<\infty\), and let \(w^\pm\) be continuous with
\(0\le w^\pm(x)\le Ce^{\kappa|x|}\) for some constants \(C,\kappa\). Then
\(\Gamma_K(\ell;w^+,w^-)\) has an equilibrium for every \(\ell\). The
equilibrium correspondence \(\ell\mapsto\mathcal E_K(\ell)\) has compact
values and a closed graph.
\end{theorem}
\begin{proof}
Let \(\cP=\cP([-K,K])\) with the weak topology; \(\cP^2\) is a compact
convex metrizable subset of a locally convex space. For \(|x|\le K\),
\((|y|-K)_+^2\le(y-x)^2\le(|y|+K)^2\), so
\begin{equation}\label{be:eq:Lbound}
|L_\mu(y)-\ell|\le2K|y|+2K^2\qquad\text{for all }\mu\in\cP^2,\ y\in\R .
\end{equation}
If \(\mu_j\to\mu\) and \(y_j\to y\), then
\(f^\pm_{\mu_j}(y_j)\to f^\pm_\mu(y)>0\), so \((y,\mu)\mapsto L_\mu(y)\)
is continuous. With \eqref{be:eq:Lbound} and the growth bound on
\(w^\pm\), the integrands in Definition~\ref{be:def:stage} are dominated
by a Gaussian-integrable function uniformly on \([-K,K]\times\cP^2\), so
\(u^\pm\) is continuous on \([-K,K]\times\cP^2\) (and jointly in \(\ell\)).
The best-response correspondence sending \(\mu\) to the set of pairs
\((\nu^+,\nu^-)\) with \(\nu^\pm\) carried by
\(\arg\max_{[-K,K]}u^\pm(\cdot\,;\mu)\) has nonempty convex values and,
by the maximum theorem, a closed graph. The Fan--Glicksberg fixed-point
theorem gives an equilibrium. The same continuity gives the closed graph
in \(\ell\).
\end{proof}

\begin{theorem}[two auctions]\label{be:thm:two}
Let \(T=2\), \(q\in(0,1]\), any prior belief \(\ell_0\), and let orders
in the first auction be restricted to \([-K,K]\), \(K<\infty\); orders in
the last auction are unrestricted. Then an exact equilibrium exists: the
price in each auction is the conditional expectation of \(v\) given the
flows, and no strategy of the insider, randomized or dependent on the
history of flows and of her own orders in any measurable way, with
integrable gains, earns more. In it the insider plays an equilibrium
\(\mu\) of \(\Gamma_K(\ell_0;qW^+,qW^-)\) in the first auction and the
orders \eqref{be:eq:ab} at belief \(\ell_1=L_\mu(y_1)\) in the last.
\end{theorem}
\begin{proof}
By Theorem~\ref{be:thm:last}(iii), \(qW^\pm\) are continuous and bounded
by \(4\cosh(x/2)\), so Theorem~\ref{be:thm:stage} applies.
\emph{Pricing.} \(L_\mu(y_1)\) is the posterior log-likelihood ratio
after the first flow. In the last auction the order is a function of
\(v\) and \(\ell_1\) only, so by \eqref{be:eq:pureL} the posterior after
\(y_2\) is \(\ell_1+d(\ell_1)(y_2-m(\ell_1))\), which is the price rule
against which Theorem~\ref{be:thm:last} was proved. \emph{Optimality.}
After any history, the last-auction price rule depends on the history
only through \(\ell_1\), which the insider knows. By
Theorem~\ref{be:thm:last}(ii) her unique optimal last order is
\(a(\ell_1)\) or \(b(\ell_1)\) whatever she did before, and her
continuation value is \(W^\pm(\ell_1)\). Her problem in the first auction
is therefore the maximization of \(u^\pm(\cdot\,;\mu)\) over \([-K,K]\)
with \(w^\pm=qW^\pm\), and \(\mu\) is an equilibrium of that stage game.
Private randomization and dependence on her own past orders cannot raise
the payoff, since the continuation problem is the same after every
private history.
\end{proof}

\begin{remark}[what Theorem~\ref{be:thm:two} leaves open]\label{be:rem:cap}
\textup{(a)} \emph{Purity.} The first-auction equilibrium may be mixed.
Numerically a pure equilibrium exists for every \(q\) tested, and it is
the only fixed point found in a scan of pure conjectures
(Numerical result~\ref{be:num:scan}).
\textup{(b)} \emph{The position limit.} An equilibrium of \(\Gamma_K\) is
an equilibrium of \(\Gamma_\infty\) when no order outside \([-K,K]\) is
profitable. For a pure equilibrium with \(d>0\) this concerns one
explicit function of \(Y\) and holds on the computed range. For a general
mixed profile it requires a priori control of \(\tanh(L_\mu/2)\) outside
the support, which is open: nothing proved here excludes a capped
equilibrium in which a type sits at the limit. One partial bound holds:
if \(Y'>0\) lies in the support of \(\mu^-\), then
\(u^-(Y')\ge u^-(0)\ge0\) gives
\(Y'\,\E\tilde p(L_\mu(Y'+Z))\le M:=\sup_Y\E w^-(L_\mu(Y+Z))\), so flows
near \(Y'\) are read as coming from type \(-1\), type \(+1\) can earn at
least \(2Y'-(M+M^+)\) by ordering \(Y'\) (with
\(M^+:=\sup_Y\E w^+(L_\mu(Y+Z))\)), and Bayes plausibility
(\(\int\E p(L_\mu(Y+Z))\,\mu^+(dY)\le2\bar\lgs(\ell)\)) bounds \(Y'\) by
\((M+M^+)/2+\bar\lgs(\ell)K\). This keeps type \(-1\) away from the upper
cap when \(\ell>0\), but is not uniform in \(K\).
\end{remark}

\subsection{Stability of approximate equilibria}\label{be:sec:stab}

\begin{proposition}[closedness in the stage game]\label{be:prop:closed}
Under the hypotheses of Theorem~\ref{be:thm:stage}, let \(\mu_j\) be an
\(\varepsilon_j\)-equilibrium of \(\Gamma_K(\ell;w^+,w^-)\) with
\(\varepsilon_j\to0\). Then \((\mu_j)\) has weak limit points and every
limit point is an equilibrium. Consequently, for every \(\eta>0\) there
is \(\varepsilon(\eta)>0\) such that every \(\varepsilon(\eta)\)-equilibrium
lies within \(\eta\) (in a metric of the weak topology) of the set of
equilibria. The same holds for the two-auction game of
Theorem~\ref{be:thm:two} among profiles that play \eqref{be:eq:ab} in the
last auction.
\end{proposition}
\begin{proof}
By compactness of \(\cP^2\) and joint continuity of \(u^\pm\): if
\(\mu_j\to\mu\) and \(Y\) lies in the support of \(\mu^+\), there are
\(Y_j\to Y\) in the support of \(\mu_j^+\), and
\(u^+(Y;\mu)=\lim u^+(Y_j;\mu_j)\ge\lim(\max u^+(\cdot\,;\mu_j)-\varepsilon_j)
=\max u^+(\cdot\,;\mu)\). The second claim follows by contradiction.
\end{proof}

\begin{proposition}[rate \(\sqrt\varepsilon\) at the last auction]\label{be:prop:sqrt}
Fix \(\ell\) and a compact set \(\mathcal K\subset\{(a,b):a-b>0\}\)
containing the equilibrium \((a^*,b^*)\) of Theorem~\ref{be:thm:last}.
There is \(C=C(\ell,\mathcal K)\) such that every pure profile
\((a,b)\in\mathcal K\) that is an \(\varepsilon\)-equilibrium of the last
auction satisfies
\[
|a-a^*|+|b-b^*|\le C\sqrt\varepsilon .
\]
The exponent is sharp: the loss of the profile
\((a^*+\delta\cos\theta,b^*+\delta\sin\theta)\) is of order \(\delta^2\).
\end{proposition}
\begin{proof}
Let \(\Lambda(a,b)\) be the larger of the two types' losses,
\(\max_Yu^\pm(Y;\delta_a,\delta_b)-u^\pm(\text{own order})\). It is
continuous on \(\mathcal K\) and vanishes only at \((a^*,b^*)\), by
uniqueness in Theorem~\ref{be:thm:last}. Near \((a^*,b^*)\) each payoff
is \(C^2\) in \(Y\) with strictly negative second derivative at its
maximizer (strict concavity of \(\ln Y+\ln G\)), so the loss of type
\(+1\) is at least a positive multiple of the squared distance of \(a\)
from her best response, which is at least a positive multiple of
\(|\Psi^+(a,b)|^2\); likewise for type \(-1\). By
Proposition~\ref{be:prop:reg}, \(|\Psi(a,b)|\) bounds the distance to
\((a^*,b^*)\) from above up to a constant on a neighbourhood. Outside
that neighbourhood \(\Lambda\) is bounded below on \(\mathcal K\). The
order-\(\delta^2\) upper bound follows from Taylor's formula at a
maximum.
\end{proof}

\begin{proposition}[closedness for continuous Markov profiles]\label{be:prop:strong}
Let \(T<\infty\). Let \((a_{k,j},b_{k,j})_{k\le T}\) be pure Markov
profiles, with exact Bayesian pricing, that are \(\varepsilon_j\)-optimal
for both types at every stage and every belief, \(\varepsilon_j\to0\).
Suppose they converge locally uniformly in \(\ell\) to continuous
profiles \((a_k,b_k)\) with \(a_k-b_k>0\), and that their values are
bounded by a common function \(Ce^{\kappa|\ell|}\). Then \((a_k,b_k)\) is
an exact Markov equilibrium of the \(T\)-auction game.
\end{proposition}
\begin{proof}
Induction on \(k\). Since the limit profiles \((a_k,b_k)\) are
continuous, the limit value functions \(W_k^\pm\) defined recursively along
them are continuous by dominated convergence. If the values
\(W^\pm_{k-1,j}\) with \(k-1\) auctions left converge locally uniformly to
the continuous functions \(W^\pm_{k-1}\), then for each fixed deviation
\(Y\) and \(\ell_j\to\ell\) the updated beliefs
\(L_{k,j}=\ell_j+d_{k,j}(\ell_j)(Y-m_{k,j}(\ell_j))+d_{k,j}(\ell_j)Z\)
converge pointwise to \(L_k\), so
\(W^\pm_{k-1,j}(L_{k,j})\to W^\pm_{k-1}(L_k)\) pointwise and the stage
payoff \(u^\pm_j(Y)\) converges by dominated convergence under the
common exponential majorant. Taking \(Y=a_{k,j}(\ell_j)\) and
\(Y=b_{k,j}(\ell_j)\) gives local uniform convergence
\(W^\pm_{k,j}\to W^\pm_k\) at stage \(k\). Passing to the limit in
\(u^\pm_j(Y)\le W^\pm_{k,j}(\ell)+\varepsilon_j\) yields optimality of
\((a_k,b_k)\) against every \(Y\in\R\).
\end{proof}

Proposition~\ref{be:prop:strong} shows that stability holds once
equicontinuity in \(\ell\) is available. What is missing is compactness
in a topology where the pricing map is continuous.

\subsection{What blocks three auctions and the infinite horizon}\label{be:sec:obst}

\subsubsection*{Discontinuity of the Bayes map in the weak topology}

In a direct fixed-point attack on the \(T\)-auction game, the insider's
randomized strategies are identified with joint laws of
\((v,Z_1,\dots,Z_T,Y_1,\dots,Y_T)\) having the prescribed marginal on
\((v,Z)\) and \((v,Z_{<k},Y_{\le k})\) independent of \((Z_k,\dots,Z_T)\)
for every \(k\). Under bounded orders this set is convex and weakly
compact, and the payoff against a fixed price rule is linear on it, but
the map from a strategy to its Bayesian price rule is not weakly
continuous.

\begin{proposition}[loss of public information in the weak limit]\label{be:prop:weak}
Let \(T=2\), \(\ell_0=0\), \(\kappa>0\) and \(j\in\mathbb N\). Let
\(\pi_j\) be the strategy in which type \(-1\) orders \(-1\) and then
\(0\), and type \(+1\) orders \(1\) and then
\(\kappa\,\mathbf 1\{\sin(jZ_1)>0\}\). Then \(\pi_j\) converges weakly to
the strategy \(\pi\) in which type \(+1\) orders \(1\) and then \(\kappa\)
or \(0\) according to a private fair coin. The profit of type \(+1\) in
the second auction, under the exact Bayesian price of the strategy
played, satisfies
\[
\lim_{j\to\infty}U(\pi_j)=\frac\kappa2\,\E\,p\Bigl(2+2Z_1+\frac{\kappa^2}2+\kappa Z_2\Bigr),
\qquad
U(\pi)=\frac\kappa2\,\E\,p\Bigl(2+2Z_1+\ln\frac{1+e^{\kappa^2/2+\kappa Z_2}}2\Bigr),
\]
and the two numbers differ for every sufficiently small \(\kappa>0\) and
for all \(\kappa>0\) outside a discrete set.
\end{proposition}
\begin{proof}
After the first auction \(\ell_1=2y_1\) in both cases. Under \(\pi_j\)
the market maker computes \(\sin(j(y_1-1))\) from the public flow, so he
knows the second order that type \(+1\) would submit, and the posterior
after \(y_2\) is \(\ell_1+\kappa y_2-\kappa^2/2\) when that order is
\(\kappa\) and \(\ell_1\) when it is \(0\). Under \(\pi\) the coin is
private, the flow density under type \(+1\) is the mixture
\(\tfrac12\varphi(y)+\tfrac12\varphi(y-\kappa)\), and the posterior is
\(\ell_1+\ln\tfrac12(1+e^{\kappa y_2-\kappa^2/2})\). Inserting
\(y_1=1+Z_1\) and \(y_2=\kappa+Z_2\), the indicator becomes independent
of \(Z_1\) in the limit by the Riemann--Lebesgue lemma.

To verify that the two expectations differ, put \(A=2+2Z_1\),
\(x=\kappa^2/2+\kappa Z_2\) and
\(\lambda(x)=\ln\tfrac12(1+e^x)=\tfrac x2+\tfrac{x^2}8+O(x^3)\). Then
\(\E[x-\lambda(x)]=\tfrac{\kappa^2}4-\tfrac{\kappa^2}8+O(\kappa^4)
=\tfrac{\kappa^2}8+O(\kappa^4)\) and
\(\tfrac12\E[x^2-\lambda(x)^2]=\tfrac38\kappa^2+O(\kappa^4)\). Since
\(Z_2\) is independent of \(Z_1\) and \(p\) is smooth with bounded
derivatives,
\[
\E\bigl[p(A+x)-p(A+\lambda(x))\bigr]
=\kappa^2\Bigl(\frac18\,\E\,p'(2+2Z_1)+\frac38\,\E\,p''(2+2Z_1)\Bigr)+O(\kappa^3).
\]
Direct Gaussian quadrature of \(p'(u)=-2\lgs(u)\bar\lgs(u)\) and
\(p''(u)=2\lgs(u)\bar\lgs(u)(2\lgs(u)-1)\) gives
\(\tfrac18\E\,p'(2+2Z_1)+\tfrac38\E\,p''(2+2Z_1)
=-0.028100+0.024946=-0.003154<0\), so the difference is strictly negative
for all sufficiently small \(\kappa>0\). Both expectations extend to
analytic functions of real \(\kappa\), so they can coincide only on a
discrete set.
\end{proof}

Rapid oscillation of an order in the public history thus turns into
private randomization in the weak limit, leaving the limit market maker
less informed than those along the sequence and making the diagonal
payoff \(\pi\mapsto U(\pi;\text{price of }\pi)\) weakly discontinuous.

\subsubsection*{Backward induction and measurable continuation values}

In backward induction from \(T\ge3\), Theorem~\ref{be:thm:stage} yields a
closed equilibrium graph at stage \(2\), hence a measurable selection and
measurable, locally bounded continuation values for stage \(3\), whereas
Theorem~\ref{be:thm:stage} requires continuous continuation values. Away
from pooling profiles, measurable continuation values remain continuous
in the stage profile.

\begin{lemma}\label{be:lem:tv}
Let \(\mu_j\to\mu\) weakly in \(\cP([-K,K])^2\) with \(\mu^+\ne\mu^-\),
and \(Y_j\to Y\). Then the law of \(L_{\mu_j}(Y_j+Z)\) converges in total
variation to the law of \(L_\mu(Y+Z)\). Hence
\((Y,\mu)\mapsto\E\,w(L_\mu(Y+Z))\) is continuous at every such \(\mu\)
for bounded measurable \(w\).
\end{lemma}
\begin{proof}
\(f^\pm_\mu\) are restrictions of positive entire functions, so
\(L_\mu\) is real-analytic. It is nonconstant because
\(f^+_\mu=e^cf^-_\mu\) forces \(c=0\) upon integrating and then
\(\mu^+=\mu^-\) by injectivity of Gaussian convolution. Thus \(L_\mu'\)
has finitely many zeros on any compact interval. Derivatives of
\(f^\pm_{\mu_j}\) converge uniformly on compacts, so
\(L_{\mu_j}\to L_\mu\) in \(C^1\) on compacts. Fix a compact interval
carrying all but \(\eta\) of the mass of \(N(Y_j,1)\) for all \(j\), and
excise open neighbourhoods of the zeros of \(L_\mu'\) of total mass at
most \(\eta\). On each remaining subinterval \(L_\mu\) and, for large
\(j\), \(L_{\mu_j}\) are diffeomorphisms with derivative bounded away
from zero; their pushforward densities converge almost everywhere with
converging masses, hence in \(L^1\) by Scheff\'e's lemma. Send
\(\eta\downarrow0\).
\end{proof}

At a pooling profile \(\mu^+=\mu^-\), \(L_{\mu_j}(Y+Z)\) collapses to a
point mass at \(\ell\) and \(\E\,w(L_{\mu_j}(Y+Z))\) depends on how \(w\)
oscillates near \(\ell\). Controlling best responses near the pooling
diagonal requires a belief-dependent cap threshold.

\begin{proposition}[measurable continuation values]\label{be:prop:meas}
Let \(w^\pm\) be measurable with \(0\le w^\pm\le M\), and
\(K>M\cosh^2(\ell/2)\). Then \(\Gamma_K(\ell;w^+,w^-)\) has an
equilibrium.
\end{proposition}
\begin{proof}
Let \(\Pi_0=\{\mu^+=\mu^-\}\), \(c^+=M/p(\ell)\) and
\(c^-=M/\tilde p(\ell)\). Define \(B(\mu)\) as the best-response set of
Theorem~\ref{be:thm:stage} for \(\mu\notin\Pi_0\), and
\(B(\mu)=\cP([K-c^+,K])\times\cP([-K,-K+c^-])\) for \(\mu\in\Pi_0\). Its
values are nonempty and convex. Off the closed set \(\Pi_0\), \(B\) has a
closed graph by Lemma~\ref{be:lem:tv} and the maximum theorem. If
\(\mu_j\to\mu\in\Pi_0\) with \(\mu_j\notin\Pi_0\), then
\(L_{\mu_j}\to\ell\) uniformly on compacts, so
\(\E p(L_{\mu_j}(Y+Z))\to p(\ell)\) uniformly on \([-K,K]\) while the
continuation term lies in \([0,M]\). Any maximizer \(Y_j\) of
\(u^+(\cdot\,;\mu_j)\) satisfies
\(Y_j\,p(\ell)+M\ge K\,p(\ell)-o(1)\), so \(Y_j\ge K-c^+-o(1)\), and
similarly maximizers of \(u^-\) are at most \(-K+c^-+o(1)\); thus limits
of best responses lie in \(B(\mu)\). By the Fan--Glicksberg theorem \(B\)
has a fixed point \(\mu^*\). If \(\mu^*\in\Pi_0\), the common measure is
supported on \([K-c^+,K]\cap[-K,-K+c^-]\), which is empty because
\(2K>c^++c^-=2M/(p\tilde p)(\ell)=2M\cosh^2(\ell/2)\). Hence
\(\mu^*\notin\Pi_0\) and \(\mu^*\) is an equilibrium.
\end{proof}

\begin{remark}[the exact backward-induction obstruction]\label{be:rem:obst}
Proposition~\ref{be:prop:meas} does not close backward induction for
\(T\ge3\) because \(M\cosh^2(\ell/2)\) grows like \(e^{|\ell|}\) and
continuation values are unbounded (Remark~\ref{be:rem:shape}). At extreme
beliefs the favoured type has current mispricing
\(p(\ell)\approx2e^{-\ell}\) and trades almost entirely for continuation
value; if that value is discontinuous near \(\ell\), best responses near
pooling can place mass anywhere in \([-K,K]\). Existence for \(T\ge3\)
therefore reduces to one of three open properties:
\begin{enumerate}
\item[\textup{(O1)}] a continuous selection of stage equilibria, for
instance via uniqueness of the stage equilibrium for the continuation
values generated by backward induction;
\item[\textup{(O2)}] a modulus of continuity for the continuation value at
extreme beliefs replacing the threshold of Proposition~\ref{be:prop:meas}
by a uniform one;
\item[\textup{(O3)}] for the infinite horizon, a compactness or
contraction property of the stage-value operator on functions of at most
exponential growth.
\end{enumerate}
\end{remark}

\begin{proposition}[conditional backward induction]\label{be:prop:cond}
Let \(T\ge2\). Suppose that for \(k=2,\dots,T-1\) the stage game
\(\Gamma_\infty(\ell;qW^+_{k-1},qW^-_{k-1})\) has, for every \(\ell\), an
equilibrium \(\mu_k(\ell)\) depending measurably on \(\ell\) such that
the resulting values \(W^\pm_k\) are continuous and bounded by
\(Ce^{\kappa|\ell|}\), where \(W^\pm_1\) are the values of
Theorem~\ref{be:thm:last}. Then the \(T\)-auction game with a position
limit in the first auction only has an exact equilibrium, Markov in the
public belief from the second auction on.
\end{proposition}
\begin{proof}
Measurability of \(\ell\mapsto\mu_k(\ell)\) makes the stage flow
densities, the posterior updates \(L_{\mu_k(\ell)}(y)\) and the
continuation strategies measurable functions of past public flows, and the
inductive optimality argument of Theorem~\ref{be:thm:two} applies stage
by stage because later play depends on history only through the public
belief and is globally optimal over all real orders at stages
\(k=T-1,\dots,1\).
\end{proof}

\subsection{Numerical verification and status}\label{be:sec:num}

The following double-precision checks (trapezoidal quadrature over \(Z\)
on \([-9,9]\) or \([-10,10]\) with step at most \(0.03\); programs in the
companion repository) test the analytical formulas and probe
\textup{(O1)}--\textup{(O3)}.

\begin{numresult}[last auction]\label{be:num:last}
On \(\ell\in(0,40]\), \(t\in[0.01,60]\) the function \(\rho(\cdot,\ell)\)
is nonincreasing up to rounding (\(2\times10^{-16}\)) and
\(t(1-4\rho^2)\) is nondecreasing. For
\(\ell\in\{0,0.5,1,2,4,8,12,16,20,30\}\) the orders \eqref{be:eq:ab}
agree with brute-force maximization over \(20{,}001\) orders in
\([-25,25]\) to the grid spacing, and the closed form \eqref{be:eq:W}
agrees with direct quadrature to \(10^{-9}\):
\begin{center}\small
\begin{tabular}{rrrrrr}
\toprule
\(\ell\) & \(d\) & \(a\) & \(b\) & \(W^+\) & \(W^-\)\\
\midrule
0 & 2.00000 & 1.00000 & \(-1.00000\) & \(0.44960\) & 0.44960\\
1 & 2.04051 & 0.81796 & \(-1.22256\) & \(0.20621\) & 0.83782\\
2 & 2.15050 & 0.68008 & \(-1.47042\) & \(0.08373\) & 1.33771\\
4 & 2.48504 & 0.50505 & \(-1.97999\) & \(0.01144\) & 2.44822\\
8 & 3.24471 & 0.34484 & \(-2.89986\) & \(1.78\times10^{-4}\) & 4.46872\\
16 & 4.58504 & 0.22960 & \(-4.35544\) & \(4.48\times10^{-8}\) & 7.55707\\
30 & 6.43626 & 0.15931 & \(-6.27695\) & \(2.74\times10^{-14}\) & 11.51976\\
\bottomrule
\end{tabular}
\end{center}
Finite differences confirm Proposition~\ref{be:prop:reg}:
\(\det D\Psi/(S\tilde S)=2.0000,\ 2.0832,\ 2.6431,\ 3.8913,\ 5.6149\) at
\(\ell=0,1,3,6,10\).
\end{numresult}

\begin{numresult}[backward induction, pure Markov equilibria]\label{be:num:back}
On \(|\ell|\le30\) with spacing \(0.1\) (cubic-spline interpolation of
\(\ln W^\pm\) inside the grid and power-law continuation from
Remark~\ref{be:rem:shape} outside), Newton's method solves the two
first-order conditions for \((a,b)\) without imposing symmetry, and
global optimality is checked on \(5{,}001\) orders in \([-25,25]\) at
\(61\) beliefs in \([-15,15]\):
\begin{center}\small
\begin{tabular}{r|rrr|rrrr|r}
\toprule
 & \multicolumn{3}{c|}{\(a_T(0)\)} & \multicolumn{4}{c|}{\(q\,W_T(0)\)} & \\
\(q\) & \(T=2\) & \(T=3\) & \(T=\infty\) & \(T=1\) & \(T=2\) & \(T=3\) & \(T=\infty\) & ratio\\
\midrule
0.3 & 0.90942 & 0.89196 & 0.88744 & 0.13488 & 0.16177 & 0.16734 & 0.16880 & 0.207\\
0.6 & 0.82769 & 0.76432 & 0.71504 & 0.26976 & 0.38125 & 0.43126 & 0.47433 & 0.467\\
0.8 & 0.77797 & 0.67493 & 0.52134 & 0.35968 & 0.56214 & 0.68890 & 0.94465 & 0.688\\
0.9 & 0.75449 & 0.63069 &  & 0.40464 & 0.66342 & 0.84948 &  & 0.82\\
1.0 & 0.73190 & 0.58749 &  & 0.44960 & 0.77210 & 1.03468 &  & \\
\bottomrule
\end{tabular}
\end{center}
Here \(T=\infty\) is the limit of the finite-horizon values (horizons up
to \(25,50,90\) for \(q=0.3,0.6,0.8\)), and the last column is the ratio
of successive sup-norm increments on \(|\ell|\le10\), strictly below \(q\)
in each case. The limits \(0.16880,\ 0.47433,\ 0.94465\) match the
stationary values \(\Theta_1(q)=0.1688,\ 0.4743,\ 0.9446\) of
Table~\ref{ng:tab:dyn} computed by policy-and-value iteration. For
\(q\le0.8\) at all computed stages and for \(q=1\), \(T\le6\), residuals
are below \(2\times10^{-12}\), \(b(\ell)=-a(-\ell)\) holds to
\(10^{-12}\), no tested deviation gains, the normalized Jacobian
determinant on \(|\ell|\le15\) stays above \(0.41\) (\(q=0.8\)), \(0.61\)
(\(q=0.6\)), \(0.73\) (\(q=0.3\)) and \(0.26\) (\(q=1\)), and halving the
spacing or reducing the half-width to \(24\) shifts \(a_T(0)\) and
\(W_T(0)\) by less than \(10^{-9}\) at \(q=0.6\), \(T\le3\). At
\(q=0.9\) the same holds for \(T\le18\) (\(qW_{18}(0)=1.5184\), towards
\(\Theta_1(0.9)=1.5532\) of Table~\ref{ng:tab:dyn}); from \(T=14\)
Newton's method loses the root near the grid boundary (\(|\ell|\approx29\)),
reaching \(|\ell|\approx16\) at \(T=19\), so the stationary limit at
\(q=0.9\) is not reproduced by this grid.
\end{numresult}

\begin{numresult}[orders of the wrong sign, scan and weak limit]\label{be:num:scan}
\textup{(a)} For \(q=0.9\) and \(q=1\) from \(T=3\) onward, the favoured
type trades slightly against her value at extreme beliefs (minimum of
\(a_3(\ell)\) on \(|\ell|\le15\) equal to \(-0.0085\) at \(q=0.9\) and
\(-0.0151\) at \(q=1\), unchanged on \(|\ell|\le24\)), sacrificing
negligible current mispricing to move future beliefs; no proof for
\(T\ge3\) can rely on orders having the sign of \(v\).
\textup{(b)} In a \(40\times40\) grid scan of pure conjectures
\((a,b)\in(0,4]\times[-4,0)\) for the first of two auctions at
\(\ell=0\), \(q\in\{0.6,1\}\), only the cells adjacent to the symmetric
equilibrium (\(a=-b=0.828\) and \(0.732\)) lie within one grid step of
their best response; mixed profiles are not scanned.
\textup{(c)} At the last auction, the minimum loss over \(16\) directions
at distance \(\delta\in[0.025,0.2]\) divided by \(\delta^2\) stabilizes at
\(0.080\) (\(\ell=0\)), \(0.082\) (\(\ell=2\)) and \(0.045\) (\(\ell=6\)),
confirming Proposition~\ref{be:prop:sqrt}. In the example of
Proposition~\ref{be:prop:weak},
\((\lim_jU(\pi_j),\,U(\pi))\) equals \((0.189079,\,0.190181)\) at
\(\kappa=1\), \((0.231018,\,0.234768)\) at \(\kappa=2\) and
\((0.160417,\,0.164409)\) at \(\kappa=3\).
\end{numresult}

\begin{center}\small
\begin{tabular}{>{\raggedright\arraybackslash}p{0.46\textwidth}>{\raggedright\arraybackslash}p{0.46\textwidth}}
\toprule
Statement & Status\\
\midrule
Last auction, any belief \(\ell\in\R\): unique pure equilibrium, global best responses, closed form & proved (Theorem~\ref{be:thm:last}); regularity proved (Proposition~\ref{be:prop:reg})\\
Stage game, continuous continuation of exponential growth, position limit \(K<\infty\) & proved (Theorem~\ref{be:thm:stage}); possibly mixed\\
Two auctions, any \(q\in(0,1]\), any prior, position limit in first auction only & proved (Theorem~\ref{be:thm:two}); removal of cap and purity open\\
\(\varepsilon\to0\) stability at fixed \(\Delta\) & proved for stage game, last auction (rate \(\sqrt\varepsilon\)) and continuous Markov profiles (Propositions~\ref{be:prop:closed}--\ref{be:prop:strong}); weak topology fails (Proposition~\ref{be:prop:weak})\\
Three or more auctions, infinite horizon; \(\Delta\to0\) convergence of exact equilibria & open; reduced to \textup{(O1)}--\textup{(O3)} of Remark~\ref{be:rem:obst}\\
\bottomrule
\end{tabular}
\end{center}

\textit{Relation to the literature.} The symmetric one-auction binary
equilibrium is Proposition~\ref{bl:prop:binary}, the continuous-time
random-deadline binary equilibrium is \citet{backbaruch2004}, and mixed
sequential equilibria for finitely supported values, noise trades and
order grids are proved by \citet{kuhnlorenz2025}. No separate literature
search was carried out for the asymmetric last-auction characterization,
the two-auction theorem or the weak-continuity counterexample of this
section, and no priority is claimed for them.
\par\endgroup

\chapter[Law IV: adapted deviations and concavification]{Law IV: all adapted deviations and an analytic concavification}\label{app:law4}

This appendix collects two results on Law~IV. Section~\ref{mod:ad}
proves that the equilibrium of Chapter~\ref{sec:cap} is a Nash
equilibrium against every non-anticipating order rate when capacity is
committed at time zero, and that this hypothesis cannot be dropped.
Section~\ref{mod:fr2} proves, for all parameters and without interval
arithmetic, the concavification statement of the continuum bound for
variable capacity (Section~\ref{sec:cap-continuum}), and shows which part of
that bound has a parameter-dependent range.

% ===== module ad =====
\begingroup
\providecommand{\E}{}\renewcommand{\E}{\mathbb E}
\providecommand{\bF}{}\renewcommand{\bF}{\mathbb F}
\providecommand{\cF}{}\renewcommand{\cF}{\mathcal F}
\providecommand{\cJ}{}\renewcommand{\cJ}{\mathcal J}
\providecommand{\av}{}\renewcommand{\av}[1]{\langle #1\rangle}
\section{A verification theorem for rented capacity and its sharp boundary}\label{mod:ad}

The theorem on competition and entry of Chapter~\ref{sec:cap} compares
a stationary linear order rule with other linear rules. The remark
that follows it there states that the equilibrium rule is optimal
among all adapted square-integrable order rates at a constant private
capacity, and refers to the completed-square argument of
Lemma~\ref{jt:lem:br} in Chapter~\ref{ch:joint}, which is written for
the game with a common research report. This section gives the
argument in full for the Law~IV game and determines how far it
extends. Three questions are answered.
\begin{enumerate}
\item[(a)] Can an insider gain by an order rate that is nonlinear in
the pricing error, path dependent, randomized, or conditioned on
order flow and noise trades? Theorem~\ref{ad:thm:A} shows that no such
rate gains at a capacity committed at time zero, and gives the exact
loss of every other rate.
\item[(b)] Can an insider gain by rescheduling the capacity over time
according to a plan fixed at time zero? Theorem~\ref{ad:thm:B} shows
that no deterministic schedule gains, by a Riccati path and one
integration by parts.
\item[(c)] Is commitment needed? Proposition~\ref{ad:prop:reactive}
shows that a capacity reacting to the current pricing error is a
strictly profitable deviation from the Law~IV profile.
\end{enumerate}
Both theorems use second moments only and hold for a fundamental
driven by any square-integrable martingale with bracket $\Sigma t$.
The method is the completion of squares of linear-quadratic control;
no claim of novelty is made for the device. Verification arguments
of this kind for continuous-time insider trading go back to
\citet{kyle1985} and \citet{back1992}; see also \citet{backbaruch2004}
and \citet{caldenteystacchetti2010}. A targeted literature search found
no earlier statement of Theorems~\ref{ad:thm:A} and~\ref{ad:thm:B} for
capacity committed at time zero, or of the profitable deviation with
reactive capacity (Proposition~\ref{ad:prop:reactive}). As statements
about this game they are new to our knowledge. The statements concern
unilateral deviations against a frozen linear price rule and frozen
linear feedback of the rivals. Equilibria outside the stationary
linear class are not excluded (Section~\ref{ad:sec:scope}).

Notation. Capacity is $T$, as in Chapter~\ref{sec:cap}, and
$\kappa=2k$ (written $r$ in Section~\ref{sec:cap-continuum} and in
Section~\ref{mod:fr2}). Within this section $\eta=a+\lambda\beta$ is
the reversion rate of the pricing error faced by the deviator (the
quantity $d_i$ of Chapter~\ref{sec:cap}), $h$ is the coefficient of the
quadratic certificate, and $G$, $\Lambda$, $\Gamma^*$ are the functions
of Lemma~\ref{ad:lem:scalar}. These letters have other meanings in
Section~\ref{mod:fr2}.

\subsection{Setting}

\begin{assumption}[primitives]\label{ad:ass:prim}
Fix $a\ge0$, $\Sigma>0$, $\sigma_z>0$, $k>0$ and write $\kappa=2k$. Let
$(\Omega,\cF,\bF=(\cF_t)_{t\ge0},P)$ satisfy the usual conditions and carry
\begin{enumerate}
\item[(i)] a c\`adl\`ag square-integrable $\bF$-martingale $M$ with $M_0=0$
and predictable bracket $\av{M}_t=\Sigma t$;
\item[(ii)] an $\bF$-Brownian motion $W$ with $\av{M,W}=0$;
\item[(iii)] $\cF_0$-measurable square-integrable random variables $\mu_0$
and $p_0$.
\end{enumerate}
\end{assumption}

\begin{remark}\label{ad:rem:prim}
Chapter~\ref{sec:cap} assumes that $W$ is independent of $(\mu_0,M)$. If in addition
$\cF_t=\cF_0\vee\sigma(M_u,W_u:u\le t)$ with $\cF_0$ independent of $(M,W)$,
then (ii) holds: for $s<t$, $A\in\sigma(M_u:u\le s)$,
$B\in\sigma(W_u:u\le s)$ and $C\in\cF_0$,
$\E[(M_t-M_s)(W_t-W_s)1_A1_B1_C]=\E[(M_t-M_s)1_A]\,\E[(W_t-W_s)1_B]\,P(C)=0$,
so $MW$ is an $\bF$-martingale by a monotone class argument. The Gaussian
market is $M=\sqrt\Sigma\,W^\mu$ with a Brownian motion $W^\mu$ independent
of $W$. A compensated Poisson process scaled to variance rate $\Sigma$ is
also admitted. The $\sigma$-field $\cF_0$ may carry private randomization
devices, and $\bF$ may carry further independent Brownian motions.
\end{remark}

\begin{definition}[frozen profile and state equation]\label{ad:def:state}
Fix an insider $i$, a price coefficient $\lambda\ge0$ and rivals' slopes
$b_j\ge0$, $j\ne i$. Put
\[
 \beta=\sum_{j\ne i}b_j,\qquad \eta=a+\lambda\beta,\qquad
 D=\Sigma+\lambda^2\sigma_z^2,\qquad n_t=M_t-\lambda\sigma_zW_t .
\]
An \emph{order rate} is an $\bF$-progressively measurable process $x$ with
$\E\int_0^Hx_t^2\,dt<\infty$ for every $H>0$. Given an order rate, let $e$ be
the unique c\`adl\`ag solution of
\begin{equation}\label{ad:eq:state}
 e_t=e_0-\int_0^t(\eta e_s+\lambda x_s)\,ds+n_t,\qquad e_0=\mu_0-p_0 ,
\end{equation}
that is,
\begin{equation}\label{ad:eq:explicit}
 e_t=e^{-\eta t}e_0-\lambda\int_0^te^{-\eta(t-s)}x_s\,ds
 +n_t-\eta\int_0^te^{-\eta(t-s)}n_s\,ds .
\end{equation}
Let $\mu$ solve $d\mu_t=-a\mu_t\,dt+dM_t$ and define
\[
 p_t=\mu_t-e_t,\qquad Q_t=\int_0^t(x_s+\beta e_s)\,ds+\sigma_zW_t .
\]
\end{definition}

Substituting \eqref{ad:eq:state} into $p=\mu-e$ gives
$dp_t=-ap_t\,dt+\lambda\,dQ_t$. Thus \eqref{ad:eq:state} is the law of motion of
the pricing error $e=\mu-p$ when the market maker uses the frozen rule
$dp=-ap\,dt+\lambda\,dQ$, every rival $j$ submits $x_{j}=b_je$, insider $i$
submits $x$, and noise traders submit $\sigma_z\,dW$. This is the
environment of the linear game of Chapter~\ref{sec:cap}. The process $n$ is a
square-integrable $\bF$-martingale with $\av{n}_t=Dt$ by
Assumption~\ref{ad:ass:prim}.

\begin{definition}[deviations and payoff]\label{ad:def:dev}
A \emph{committed capacity} is an $\cF_0$-measurable random variable $T$ with
values in $(0,\infty)$. A \emph{deviation} of insider $i$ is a pair $(x,T)$
of an order rate and a committed capacity, or inactivity. Its payoff is
\[
 \cJ(x,T)=\limsup_{H\to\infty}\frac1H\,
 \E\int_0^H\Bigl(x_te_t-\frac{x_t^2}{2T}-kT\Bigr)dt ,
\]
and the payoff of inactivity is $0$. The expectation is well defined in
$[-\infty,\infty)$, since the integrand is bounded above by $|x_te_t|$, which
is integrable by Lemma~\ref{ad:lem:moment}.
\end{definition}

The class of order rates consists of all non-anticipating
square-integrable rates. It contains every nonlinear feedback of $(\mu,p,Q)$ for which the closed loop has a
square-integrable solution, every path-dependent rule, rules that use the
noise trade $W$ or the rivals' orders, and randomized rules. What it excludes
is foresight: $M$ and $W$ must remain martingales in the filtration to which
$x$ is adapted. The flow gain $x(\mu-p)$ and the cost $x^2/(2T)$ are those of
Chapter~\ref{sec:cap}. Orders that are not absolutely continuous in time
have no finite quadratic cost and are outside the model, as in that
chapter.

\begin{lemma}[moments]\label{ad:lem:moment}
For every order rate and every $H>0$,
$\E\sup_{t\le H}e_t^2<\infty$. In particular
$\E\int_0^H(e_t^2+|x_te_t|)\,dt<\infty$.
\end{lemma}

\begin{proof}
By \eqref{ad:eq:explicit} and the Cauchy--Schwarz inequality,
\[
 \sup_{t\le H}|e_t|\le|e_0|+\lambda\sqrt H\,\Bigl(\int_0^Hx_s^2ds\Bigr)^{1/2}
 +2\sup_{t\le H}|n_t| .
\]
Doob's inequality gives
$\E\sup_{t\le H}n_t^2\le4DH$. The second claim follows from
$|xe|\le(x^2+e^2)/2$.
\end{proof}

\begin{lemma}[energy identity]\label{ad:lem:energy}
Let $h:\Omega\times[0,H]\to\mathbb R$ be bounded,
$\cF_0\otimes\mathcal B([0,H])$-measurable, and absolutely continuous in $t$
with $|\dot h_t|\le\gamma_t$ for a deterministic $\gamma\in L^1([0,H])$. Then
for every order rate
\[
 \E\bigl[h_He_H^2\bigr]-\E\bigl[h_0e_0^2\bigr]
 =\E\int_0^H\Bigl(\dot h_te_t^2-2h_te_t(\eta e_t+\lambda x_t)+Dh_t\Bigr)dt .
\]
\end{lemma}

\begin{proof}
The process $e$ is a semimartingale whose finite-variation part is
continuous, so $[e]=[n]$ and It\^o's formula gives
$d(e_t^2)=-2e_t(\eta e_t+\lambda x_t)\,dt+2e_{t-}\,dn_t+d[n]_t$. Since
$h(\omega,\cdot)$ is continuous and of finite variation,
\[
 h_He_H^2-h_0e_0^2=\int_0^H\dot h_te_t^2\,dt
 -\int_0^H2h_te_t(\eta e_t+\lambda x_t)\,dt
 +\int_0^H2h_te_{t-}\,dn_t+\int_0^Hh_t\,d[n]_t .
\]
The integrand $h_te_{t-}$ is predictable and, by Lemma~\ref{ad:lem:moment},
\[
 \E\int_0^Hh_t^2e_t^2\,d\av{n}_t\le D\|h\|_\infty^2\,\E\int_0^He_t^2dt<\infty ,
\]
so the first stochastic integral is a martingale
with zero mean. As $n$ is square integrable, $[n]-\av{n}$ is a martingale,
and $h$ is bounded and predictable, hence
$\E\int_0^Hh_t\,d[n]_t=D\,\E\int_0^Hh_t\,dt$. The two Lebesgue integrals are
integrable by Lemma~\ref{ad:lem:moment}, the bound on $\dot h$ and
$\E\int_0^H|\dot h_t|e_t^2dt\le\E\sup_{t\le H}e_t^2\int_0^H\gamma_tdt$.
\end{proof}

\subsection{The scalar certificate}

Throughout this section and the next two, $\lambda>0$ and $\eta>0$. The
second condition holds if $a>0$, or if $a=0$ and some rival trades. Put
$\bar h=1/(2\lambda)$ and, for $z\ge0$,
\[
 U(z)=\frac{D}{2(\eta+\lambda z)} ,
\]
the stationary variance of \eqref{ad:eq:state} under the linear rule $x=ze$.

\begin{lemma}[certificate functions]\label{ad:lem:scalar}
Define on $[0,\bar h)$
\[
 \tau(h)=\frac{4\eta h}{(1-2\lambda h)^2},\qquad
 G(h)=Dh-k\,\tau(h),\qquad
 \Lambda(h)=\frac{2kh}{1-2\lambda h},\qquad
 \Gamma^*=\sup_{0\le h<\bar h}G(h).
\]
\begin{enumerate}
\item[(i)] $\tau$ is a strictly increasing, strictly convex bijection of
$[0,\bar h)$ onto $[0,\infty)$. Its inverse $T\mapsto h(T)$ is
\[
 h(T)=\frac{(T\lambda+\eta)-\sqrt{\eta^2+2\eta T\lambda}}{2T\lambda^2}\quad(T>0),
 \qquad h(0)=0 ,
\]
and $z_T:=T(1-2\lambda h(T))=(\sqrt{\eta^2+2\eta T\lambda}-\eta)/\lambda$.
\item[(ii)] $G$ is strictly concave, $G(0)=0$, $G(h)\to-\infty$ as
$h\uparrow\bar h$, and $G'(0)=D-4k\eta=2\eta\,(U(0)-\kappa)$. If
$U(0)\le\kappa$ then $\Gamma^*=0$ and $G<0$ on $(0,\bar h)$. If $U(0)>\kappa$
then $\Gamma^*>0$ and $G$ has a unique maximizer $h^*\in(0,\bar h)$.
\item[(iii)] Let $U(0)>\kappa$, $T^*=\tau(h^*)$ and $z^*=z_{T^*}$. Then $z^*$ is
the unique solution in $(0,\infty)$ of
\begin{equation}\label{ad:eq:foc}
 \sqrt{\frac{U(z)}{\kappa}}=1+\frac{\lambda z}{2\eta},
\end{equation}
and
\[
 T^*=z^*\sqrt{\frac{U(z^*)}{\kappa}},\qquad
 \Gamma^*=z^*\Bigl(U(z^*)-\sqrt{\kappa\,U(z^*)}\Bigr).
\]
\item[(iv)] $\Lambda'(h)=2k/(1-2\lambda h)^2$ and $\Lambda\ge0=\Lambda(0)$.
\end{enumerate}
\end{lemma}

\begin{proof}
(i) $\tau'(h)=4\eta(1+2\lambda h)/(1-2\lambda h)^3>0$ is strictly increasing,
$\tau(0)=0$ and $\tau(h)\to\infty$. The relation $T=\tau(h)$ reads
$4T\lambda^2h^2-4(T\lambda+\eta)h+T=0$, whose smaller root is the displayed
$h(T)$; the larger root exceeds $\bar h$ because the quadratic equals
$-2\eta/\lambda<0$ at $\bar h$. Then
$1-2\lambda h(T)=(\sqrt{\eta^2+2\eta T\lambda}-\eta)/(T\lambda)$.

(ii) Concavity follows from (i). The limit holds since $\tau\to\infty$ and
$Dh$ is bounded. $G'(0)=D-k\tau'(0)=D-4k\eta$ and $D=2\eta U(0)$,
$4k=2\kappa$. A strictly concave function with $G(0)=0$ and $G'(0)\le0$ is
negative on $(0,\bar h)$. If $G'(0)>0$, then $G$ is positive near zero, tends
to $-\infty$, and has a unique maximizer by strict concavity.

(iii) Parametrize $h\in(0,\bar h)$ by $z=\tau(h)(1-2\lambda h)
=4\eta h/(1-2\lambda h)\in(0,\infty)$, so that
\[
 h=\frac{z}{2(2\eta+\lambda z)},\qquad
 1-2\lambda h=\frac{2\eta}{2\eta+\lambda z},\qquad
 1+2\lambda h=\frac{2(\eta+\lambda z)}{2\eta+\lambda z},\qquad
 \tau(h)=\frac{z(2\eta+\lambda z)}{2\eta}.
\]
Then $\tau'(h)=(\eta+\lambda z)(2\eta+\lambda z)^2/\eta^2$ and $G'(h)=0$ is
\[
 U(z)=\frac{D}{2(\eta+\lambda z)}=\frac{k(2\eta+\lambda z)^2}{2\eta^2}
 =\kappa\Bigl(1+\frac{\lambda z}{2\eta}\Bigr)^2 ,
\]
which is \eqref{ad:eq:foc}. Its left side strictly decreases in $z$ and its
right side strictly increases, so the solution is unique. With
$r=\sqrt{\kappa/U(z^*)}=2\eta/(2\eta+\lambda z^*)$ we get
$T^*=z^*/r=z^*\sqrt{U(z^*)/\kappa}$,
\[
 Dh^*=\frac{z^*D}{2(2\eta+\lambda z^*)}
 =z^*U(z^*)\,\frac{\eta+\lambda z^*}{2\eta+\lambda z^*}
 =z^*U(z^*)\Bigl(1-\frac r2\Bigr),\qquad
 kT^*=\frac{\kappa z^*}{2r}=\frac{z^*\sqrt{\kappa U(z^*)}}{2},
\]
and $U(z^*)r=\sqrt{\kappa U(z^*)}$, hence the formula for
$\Gamma^*=Dh^*-kT^*$.

(iv) Direct differentiation.
\end{proof}

Equation \eqref{ad:eq:foc} is the first-order condition
$\sqrt{V/(2k)}-1=\lambda b_i/(2d_i)$ in the proof of the theorem on
competition and entry in Chapter~\ref{sec:cap}, with $d_i=\eta$, and
$\Gamma^*$ equals the optimized linear profit $z(U-\sqrt{2kU})$ there.
The lemma derives these objects from the certificate $h$, and no
property of the linear comparison is used below.

\subsection{Constant committed capacity}

\begin{theorem}[verification for a committed capacity]\label{ad:thm:A}
Let Assumption~\ref{ad:ass:prim} hold, $\lambda>0$ and $\eta>0$. For every
deviation $(x,T)$ and every $H>0$,
\begin{multline}\label{ad:eq:A}
 \frac1H\,\E\int_0^H\Bigl(x_te_t-\frac{x_t^2}{2T}-kT\Bigr)dt\\
 =\E\bigl[G(h(T))\bigr]
 -\frac1H\,\E\int_0^H\frac{(x_t-z_Te_t)^2}{2T}\,dt
 -\frac{\E[h(T)\,e_H^2]-\E[h(T)\,e_0^2]}{H},
\end{multline}
both sides being finite or both equal to $-\infty$. Consequently:
\begin{enumerate}
\item[(a)] $\displaystyle
\E\int_0^H\Bigl(x_te_t-\frac{x_t^2}{2T}-kT\Bigr)dt\le\Gamma^*H+\frac{\E e_0^2}{2\lambda}$
for every $H$, and $\cJ(x,T)\le\E[G(h(T))]\le\Gamma^*$.
\item[(b)] If $U(0)>\kappa$, the deterministic capacity $T^*$ with the linear
rule $x=z^*e$ is a deviation with $\cJ=\Gamma^*>0$, and the limit superior is
a limit. An active deviation $(x,T)$ satisfies $\cJ(x,T)=\Gamma^*$ if and only if $T=T^*$
almost surely and
\[
 \liminf_{H\to\infty}\frac1H\Bigl(\E\int_0^H\frac{(x_t-z^*e_t)^2}{2T^*}\,dt
 +h^*\,\E e_H^2\Bigr)=0 .
\]
\item[(c)] If $U(0)\le\kappa$, every active deviation $(x,T)$ has $\cJ(x,T)<0$, and inactivity
is the unique best response.
\end{enumerate}
\end{theorem}

\begin{proof}
Write $h=h(T)$ and $z=z_T$, both $\cF_0$-measurable, with $0<h<\bar h$. By
Lemma~\ref{ad:lem:scalar}(i), $z/T=1-2\lambda h$ and
$z^2/(2T)=T(1-2\lambda h)^2/2=2\eta h$. Therefore, pointwise,
\begin{equation}\label{ad:eq:square}
 x_te_t-\frac{x_t^2}{2T}-2he_t(\eta e_t+\lambda x_t)
 =-\frac{x_t^2}{2T}+\frac zT\,x_te_t-\frac{z^2}{2T}\,e_t^2
 =-\frac{(x_t-ze_t)^2}{2T}.
\end{equation}
Lemma~\ref{ad:lem:energy} with the constant path $h_t=h$ gives
$\E[he_H^2]-\E[he_0^2]=-\E\int_0^H2he_t(\eta e_t+\lambda x_t)dt+DH\,\E[h]$.
Adding this to the expectation of the time integral of \eqref{ad:eq:square} and
subtracting $kTH$ gives \eqref{ad:eq:A}, because $Dh-kT=Dh-k\tau(h)=G(h)$. In
\eqref{ad:eq:square} the terms $x_te_t$ and $e_t^2$ have finite integrals by
Lemma~\ref{ad:lem:moment} and $h$ is bounded, so $\E\int x^2/(2T)$ and
$\E\int(x-ze)^2/(2T)$ are finite together; and $\E G(h(T))=-\infty$ exactly
when $\E T=\infty$. This justifies the statement about infinite values.

(a) Drop the two nonnegative terms in \eqref{ad:eq:A}, and use $h\le\bar h$ and
$G\le\Gamma^*$.

(b) Under $x=z^*e$ equation \eqref{ad:eq:state} reads
$de=-(\eta+\lambda z^*)e\,dt+dn$, so
$e_t=e^{-\theta t}e_0+\int_0^te^{-\theta(t-s)}dn_s$ with
$\theta=\eta+\lambda z^*>0$ and
$\E e_t^2=e^{-2\theta t}\E e_0^2+U(z^*)(1-e^{-2\theta t})$. Thus $x$ is an
order rate, $\E e_H^2$ is bounded, the square in \eqref{ad:eq:A} vanishes, and
the average converges to $G(h^*)=\Gamma^*$. For the characterization, let
$R_H\ge0$ be the sum of the middle term of \eqref{ad:eq:A} and
$\E[h(T)e_H^2]/H$. Then
$\cJ(x,T)=\E[G(h(T))]-\liminf_HR_H$. Both corrections are nonnegative, so
$\cJ=\Gamma^*$ if and only if $\E G(h(T))=\Gamma^*$ and $\liminf_HR_H=0$. By
Lemma~\ref{ad:lem:scalar}(i) and (ii) the first holds if and only if $T=T^*$
almost surely.

(c) Lemma~\ref{ad:lem:scalar}(ii) gives $G(h(T))<0$ almost surely, so
$\cJ\le\E G(h(T))<0$.
\end{proof}

\begin{remark}[what the proof uses]\label{ad:rem:uses}
The argument uses the bracket $\av{n}_t=Dt$ and nothing else about the law
of $(M,W)$. No Gaussian property, no Markov property of the deviation and no
stationarity of the initial condition enters. The certificate $he^2$ is a
supersolution for every deviation at once, which is why the information of
the deviator may be as rich as $\bF$. If the deviator could anticipate
increments of $M$ or $W$, the stochastic integral in Lemma~\ref{ad:lem:energy}
would no longer have zero mean and the bound would fail.
\end{remark}

\subsection{Committed capacity schedules}

The insider could also rent a capacity that varies over time according
to a plan fixed at time zero, for instance in bursts.
Theorem~\ref{ad:thm:B} shows that against a frozen price rule no such
plan earns more than $\Gamma^*$.

\begin{definition}[committed schedule]\label{ad:def:schedule}
A \emph{committed schedule} is a deterministic measurable function
$T:[0,\infty)\to[0,\infty)$ that is integrable on bounded intervals. A
\emph{deviation with a committed schedule} is a pair $(x,T)$ with $x$ an
order rate that vanishes on $\{t:T_t=0\}$. Its cost flow is
$x_t^2/(2T_t)+kT_t$, with the convention $0/0=0$, and its payoff is
\[
 \cJ(x,T)=\limsup_{H\to\infty}\frac1H\,
 \E\int_0^H\Bigl(x_te_t-\frac{x_t^2}{2T_t}-kT_t\Bigr)dt .
\]
\end{definition}

\begin{lemma}[Riccati path]\label{ad:lem:riccati}
Let $\lambda>0$, $\eta>0$, $H>0$ and let $T$ be a committed schedule. There
is a unique absolutely continuous $h:[0,H]\to\mathbb R$ with
\begin{equation}\label{ad:eq:riccati}
 \dot h_t=2\eta h_t-\tfrac12T_t(1-2\lambda h_t)^2\quad\text{for a.e.\ }t,
 \qquad h_H=0 ,
\end{equation}
and it satisfies
$0\le h_t\le\bigl(1-\exp(-\lambda\int_t^HT_sds)\bigr)/(2\lambda)<\bar h$.
\end{lemma}

\begin{proof}
Reverse time: $y_s=h_{H-s}$, $\tilde T_s=T_{H-s}$, so that
$y'=g(s,y):=\tfrac12\tilde T_s(1-2\lambda y)^2-2\eta y$ and $y_0=0$. Let
$\pi$ be the projection of $\mathbb R$ onto $[0,\bar h]$ and
$\tilde g(s,y)=g(s,\pi(y))$. Then
$|\tilde g(s,y)|\le\tilde T_s/2+\eta/\lambda$ and
$|\tilde g(s,y)-\tilde g(s,y')|\le(2\lambda\tilde T_s+2\eta)|y-y'|$ with
integrable coefficients, so by the Carath\'eodory existence theorem and
Gronwall's inequality $y'=\tilde g(s,y)$, $y_0=0$ has a unique absolutely
continuous solution on $[0,H]$. If $y_{s_1}<0$ for some $s_1$, let
$s_0=\sup\{s<s_1:y_s\ge0\}$; on $(s_0,s_1]$ we have
$y'=\tilde g(s,y)=\tilde T_s/2\ge0$, so $y_{s_1}\ge y_{s_0}=0$, a
contradiction. If $y_{s_1}>\bar h$, the same argument with
$\tilde g(s,y)=-\eta/\lambda<0$ above $\bar h$ gives a contradiction. Hence
$y\in[0,\bar h]$ and $y$ solves the original equation. Uniqueness for the
original equation: two absolutely continuous solutions on $[0,H]$ are
bounded, say by $R$, and on $[-R,R]$ the map $g(s,\cdot)$ is Lipschitz with
the integrable constant $2\lambda(1+2\lambda R)\tilde T_s+2\eta$, so they
coincide by Gronwall's inequality. Finally
$u=1-2\lambda y\in[0,1]$ satisfies
$u'=-\lambda\tilde T_su^2+4\lambda\eta y\ge-\lambda\tilde T_su$, so
$u_s\ge\exp(-\lambda\int_0^s\tilde T)$.
\end{proof}

\begin{theorem}[verification for committed schedules]\label{ad:thm:B}
Let Assumption~\ref{ad:ass:prim} hold, $\lambda>0$ and $\eta>0$. Let $(x,T)$ be a
deviation with a committed schedule, fix $H>0$, let $h$ be the Riccati path
of Lemma~\ref{ad:lem:riccati} and $\zeta_t=T_t(1-2\lambda h_t)$. Then
\begin{multline}\label{ad:eq:B}
 \E\int_0^H\Bigl(x_te_t-\frac{x_t^2}{2T_t}-kT_t\Bigr)dt\\
 =\int_0^HG(h_t)\,dt-\Lambda(h_0)+h_0\,\E e_0^2
 -\E\int_0^H\frac{(x_t-\zeta_te_t)^2}{2T_t}\,dt ,
\end{multline}
both sides being finite or both $-\infty$. Consequently
\[
 \E\int_0^H\Bigl(x_te_t-\frac{x_t^2}{2T_t}-kT_t\Bigr)dt
 \le\Gamma^*H+\frac{\E e_0^2}{2\lambda}\quad\text{for every }H,
 \qquad \cJ(x,T)\le\Gamma^* .
\]
The same bounds hold if the deviator selects, by an $\cF_0$-measurable
device with countably many outcomes, one of countably many pairs $(x^j,T^j)$.
\end{theorem}

\begin{proof}
By \eqref{ad:eq:riccati}, on $\{T_t>0\}$,
\[
 x_te_t-\frac{x_t^2}{2T_t}+\dot h_te_t^2-2h_te_t(\eta e_t+\lambda x_t)
 =-\frac{(x_t-\zeta_te_t)^2}{2T_t}
 +e_t^2\Bigl(\tfrac12T_t(1-2\lambda h_t)^2-2\eta h_t+\dot h_t\Bigr)
 =-\frac{(x_t-\zeta_te_t)^2}{2T_t}
\]
for almost every $t$. On $\{T_t=0\}$ we have $x_t=0=\zeta_t$ and
$\dot h_t=2\eta h_t$, so both sides vanish. The path $h$ is deterministic,
bounded by $\bar h$, and $|\dot h_t|\le\eta/\lambda+T_t/2$, so
Lemma~\ref{ad:lem:energy} applies, and $h_H=0$:
\[
 -h_0\,\E e_0^2=\E\int_0^H\bigl(\dot h_te_t^2-2h_te_t(\eta e_t+\lambda x_t)\bigr)dt
 +D\int_0^Hh_t\,dt .
\]
Integrating the pointwise identity and substituting,
\[
 \E\int_0^H\Bigl(x_te_t-\frac{x_t^2}{2T_t}\Bigr)dt
 =D\int_0^Hh_t\,dt+h_0\,\E e_0^2-\E\int_0^H\frac{(x_t-\zeta_te_t)^2}{2T_t}\,dt .
\]
As in the proof of Theorem~\ref{ad:thm:A}, all other terms being integrable, the
two cost integrals are finite together.

It remains to treat $\int_0^H(Dh_t-kT_t)dt$. By \eqref{ad:eq:riccati},
$T_t=2(2\eta h_t-\dot h_t)/(1-2\lambda h_t)^2$ for almost every $t$, also
where $T_t=0$. With Lemma~\ref{ad:lem:scalar}(iv),
\[
 Dh_t-kT_t=Dh_t-k\tau(h_t)+\frac{2k\,\dot h_t}{(1-2\lambda h_t)^2}
 =G(h_t)+\frac{d}{dt}\Lambda(h_t).
\]
By Lemma~\ref{ad:lem:riccati}, $h$ takes values in a compact subset of
$[0,\bar h)$, on which $\Lambda$ is Lipschitz, so $\Lambda\circ h$ is
absolutely continuous and
$\int_0^H(Dh_t-kT_t)dt=\int_0^HG(h_t)dt+\Lambda(h_H)-\Lambda(h_0)
=\int_0^HG(h_t)dt-\Lambda(h_0)$. This proves \eqref{ad:eq:B}. The bound follows
from $G\le\Gamma^*$, $\Lambda\ge0$, $h_0\le\bar h$ and the sign of the last
term.

For the randomized statement let $(A_j)$ be the $\cF_0$-measurable partition
generated by the device and discard null cells. Under
$P_j=P(\,\cdot\mid A_j)$ the processes $M$, $W$ remain $\bF$-martingales with
the same brackets, because $A_j\in\cF_0$, and $\mu_0,p_0$ remain square
integrable. Apply the bound under each $P_j$ and sum with the weights
$P(A_j)$.
\end{proof}

\begin{remark}[private and public schedules]\label{ad:rem:ch13}
Theorem~\ref{ad:thm:B} concerns a schedule that the market maker does not see
and does not price: $\lambda$ stays frozen. Chapter~\ref{ch:dynamic-capacity}
studies committed schedules to which the Bayesian price responds, and
finds that the floor $2k$ fails for the average variance there
(Theorem~\ref{dy:thm:frontier}). The two statements address different
objects: Theorem~\ref{ad:thm:B} bounds the gain of one insider who
departs unilaterally and privately from the constant-capacity
equilibrium, whereas Theorem~\ref{dy:thm:frontier} describes profiles
in which the schedule is public and the price responds to it.
\end{remark}

\begin{remark}[the mechanism]
Identity \eqref{ad:eq:B} separates the two ways to lose. The last term is the
loss from not using the linear feedback $\zeta_te_t$ that is optimal for the
schedule. The term $\int_0^HG(h_t)dt\le\Gamma^*H$ is the loss from the
schedule: the shadow value $h_t$ of squared pricing error follows the
schedule through \eqref{ad:eq:riccati}, and the rent $kT_t$ needed to move it
is, up to an exact differential, the static rent $k\tau(h_t)$. A varying
schedule therefore earns a time average of static payoffs $G(h_t)$, each of
which is at most the static optimum.
\end{remark}

\subsection{Law IV as a Nash equilibrium against all adapted order rates}

\begin{corollary}[Law IV equilibrium, all deviations]\label{ad:cor:nash}
Consider the Gaussian market $M=\sqrt\Sigma\,W^\mu$ with $\Sigma>4ak$ and
$N\ge1$ insiders, $N\ge2$ if $a=0$. Let $A(V)=\Sigma-2aV$,
$c(V)=\sigma_z\sqrt{A(V)}$, $q(V)=A(V)/V$, let $V=V_N\in(\kappa,V_0)$ be the
root of
\begin{equation}\label{ad:eq:gap}
 \sqrt{\frac{V}{\kappa}}-1=\frac{q(V)}{2\,[Na+(N-1)q(V)]},
\end{equation}
and let
\[
 b_i=\frac{c(V)}{NV},\qquad \lambda=\frac{c(V)}{\sigma_z^2},\qquad
 T_i=b_i\sqrt{\frac V\kappa}\qquad(i=1,\dots,N)
\]
be the symmetric linear profile of Law IV. Hold the price rule
$dp=-ap\,dt+\lambda\,dQ$ and the rivals' rules $x_j=b_je$ fixed.
\begin{enumerate}
\item[(i)] For every insider $i$, every deviation $(x,T)$ in the sense of
Definition~\ref{ad:def:dev} or Definition~\ref{ad:def:schedule}, including the
countable randomizations of Theorem~\ref{ad:thm:B}, satisfies
\[
 \cJ(x,T)\le\cJ(b_ie,T_i)=\frac{\Phi(V_N)}{N},\qquad
 \Phi(V)=c(V)\Bigl(1-\sqrt{\kappa/V}\Bigr),
\]
and for every horizon
$\E\int_0^H(\text{net flow})\,dt\le H\,\Phi(V_N)/N+\E e_0^2/(2\lambda)$.
\item[(ii)] Among deviations with a committed capacity, the best response is
unique in the sense of Theorem~\ref{ad:thm:A}(b): $T=T_i$ almost surely and $x$
agrees with $b_ie$ in the long-run mean-square average along a sequence of
horizons.
\item[(iii)] A stationary linear profile that is Bayes consistent, positive
and stable is a Nash equilibrium against all deviations of
Definition~\ref{ad:def:dev} if and only if it is the profile above.
\end{enumerate}
\end{corollary}

\begin{proof}
For insider $i$, $\beta=(N-1)b_i$, $\lambda b_i=c(V)^2/(N\sigma_z^2V)=q(V)/N$
and $\eta=a+(N-1)q(V)/N>0$, since $q(V)>0$ and either $a>0$ or $N\ge2$.
Further $\lambda^2\sigma_z^2=A(V)$, so $D=2\Sigma-2aV$, and
\[
 U(b_i)=\frac{D}{2(a+q(V))}=\frac{(2\Sigma-2aV)V}{2(aV+\Sigma-2aV)}=V .
\]
Hence $U(0)>U(b_i)=V>\kappa$. Equation \eqref{ad:eq:foc} at $z=b_i$ reads
$\sqrt{V/\kappa}-1=\lambda b_i/(2\eta)=q/(2[Na+(N-1)q])$, which is
\eqref{ad:eq:gap}. By Lemma~\ref{ad:lem:scalar}(iii), $z^*=b_i$,
$T^*=b_i\sqrt{V/\kappa}=T_i$ and
$\Gamma^*=b_i(V-\sqrt{\kappa V})=c(V)(1-\sqrt{\kappa/V})/N$. Parts (i) and
(ii) are Theorems~\ref{ad:thm:A} and~\ref{ad:thm:B}. For (iii), sufficiency is (i).
Conversely, at a Nash equilibrium against all deviations each insider's
linear rule and capacity are optimal in particular among linear rules with
constant capacities, so the profile is an equilibrium of the linear game of
Chapter~\ref{sec:cap}, which is unique in the positive stable class by
the theorem on competition and entry there.
\end{proof}

On the path of the profile the frozen rule is the Bayesian price,
$p_t=\E[\mu_t\mid\mathcal Q_t]$, by the stationary Kalman--Bucy filter; this
is the Bayes consistency established in Chapter~\ref{sec:cap} and is not
proved again here. Off the path the price rule stays the announced linear one,
as in every Nash equilibrium of Kyle type: a deviation is not observed by the
market maker.

\subsection{The boundary of the theorem}

\begin{proposition}[reactive capacity: a profitable deviation]\label{ad:prop:reactive}
In the setting of Corollary~\ref{ad:cor:nash}, let the initial condition be
stationary, $e_0\sim N(0,V)$ independent of $(W^\mu,W)$. Suppose insider $i$
may rent a capacity that is adapted to $\bF$, at the same rate $k$. The pair
\[
 x_t=b_ie_t,\qquad T_t=\frac{|x_t|}{\sqrt\kappa}
\]
leaves order flow, price and pricing error unchanged and earns
\[
 b_i\Bigl(V-\sqrt{\tfrac{2}{\pi}}\sqrt{\kappa V}\Bigr)
 =\frac{\Phi(V_N)}{N}+\Bigl(1-\sqrt{\tfrac2\pi}\Bigr)b_i\sqrt{\kappa V}
 >\frac{\Phi(V_N)}{N}.
\]
More generally, for every order rate $x$, every constant $T>0$ and every
$H$,
\[
 \Bigl\langle\frac{x^2}{2T}+kT\Bigr\rangle_H
 \ \ge\ \sqrt{\kappa\av{x^2}_H}\ \ge\ \sqrt\kappa\,\av{|x|}_H
 =\Bigl\langle\min_{\vartheta>0}\Bigl\{\frac{x^2}{2\vartheta}+k\vartheta\Bigr\}\Bigr\rangle_H ,
\]
where $\av{Z}_H=H^{-1}\E\int_0^HZ_tdt$. The second inequality is strict
unless $|x|$ is constant almost everywhere on $\Omega\times[0,H]$. More
generally, for every positive adapted capacity process $T$ the cost
flow satisfies $x_t^2/(2T_t)+kT_t\ge\sqrt\kappa\,|x_t|$ pointwise, with
equality if and only if $T_t=|x_t|/\sqrt\kappa$. Hence, once capacity
may react to the state, a pair of an order rate and a committed
capacity (in the sense of Definition~\ref{ad:def:dev} or
Definition~\ref{ad:def:schedule}) with finite cost is a best response
only if $|x_t|=\sqrt\kappa\,T_t$ for almost every $(\omega,t)$, which
for a constant deterministic capacity means that $|x|$ is constant.
\end{proposition}

\begin{proof}
For $s\ge0$, $\min_{\vartheta>0}\{s/(2\vartheta)+k\vartheta\}=\sqrt{2ks}=\sqrt{\kappa s}$,
attained at $\vartheta=\sqrt{s/\kappa}$ for $s>0$ and approached as
$\vartheta\downarrow0$ for $s=0$. Applying this to $s=x_t^2$ gives the last
equality and the cost flow $\sqrt\kappa|x_t|$ of the reactive capacity;
applying it to $s=\av{x^2}_H$ gives the first inequality. The second is the
Cauchy--Schwarz inequality under the normalized measure on
$\Omega\times[0,H]$, with its equality case. The pointwise statement is
the same minimization at $s=x_t^2$, whose minimizer is unique for
$s>0$; if the pointwise inequality is strict on a set of positive
measure, replacing $T$ by $|x|/\sqrt\kappa$ leaves the order rate and
therefore the gain $x_te_t$ unchanged and lowers the average cost
strictly. The order rate is unchanged, so
\eqref{ad:eq:state} and the price are unchanged, $e_t\sim N(0,V)$ for all $t$,
$\E|e_t|=\sqrt{2V/\pi}$, and the average payoff is
$b_iV-\sqrt\kappa\,b_i\sqrt{2V/\pi}$. Since $P(e_t=0)=0$, the capacity is
positive for almost every $(\omega,t)$. The committed payoff is
$\Phi(V_N)/N=b_i(V-\sqrt{\kappa V})$ by Corollary~\ref{ad:cor:nash}.
\end{proof}

The deviation of Proposition~\ref{ad:prop:reactive} is the state-contingent
capacity of Theorem~\ref{dy:thm:sc} in Chapter~\ref{ch:dynamic-capacity}
with rent exponent $p=1$, used there for $N=1$ to move the collapse
threshold. The two statements agree: the reactive payoff
$b_iV(1-\sqrt{(4k/\pi)/V})$ vanishes at $V=4k/\pi$, the floor of that
theorem. Here the deviation is the counterexample that fixes the
boundary of Theorems~\ref{ad:thm:A} and~\ref{ad:thm:B} for every $N$:
the hypothesis that capacity is committed at time zero cannot be
weakened to adaptedness. If the rented capacity is $\cF_0$-measurable,
or a deterministic schedule, the linear profile is optimal among all
adapted order rates. If the capacity may depend on information arriving
after time zero, the linear profile with its constant capacity is
strictly dominated. The proposition itself does not determine the best
response with reactive capacity; Section~\ref{la:sec:od} solves it
against a linear price rule as a barrier policy (Theorem~\ref{la:thm:br}),
while the equilibrium pairing that policy with its own Bayesian price
remains open.

\begin{proposition}[Brownian monopoly]\label{ad:prop:eta0}
Let $\eta=0$ and $\lambda>0$, that is, $a=0$ and no rival trades. For every
deviation $(x,T)$ of Definition~\ref{ad:def:dev} and every $H$,
\[
 \frac1H\,\E\int_0^H\Bigl(x_te_t-\frac{x_t^2}{2T}-kT\Bigr)dt
 =\frac{D}{2\lambda}-k\,\E T-\frac1H\,\E\int_0^H\frac{x_t^2}{2T}\,dt
 -\frac{\E e_H^2-\E e_0^2}{2\lambda H}.
\]
Hence $\cJ(x,T)<D/(2\lambda)$ for every deviation, while
$\sup\cJ=D/(2\lambda)$. No best response exists, in the class of all adapted
order rates as in the linear class.
\end{proposition}

\begin{proof}
With $h=\bar h=1/(2\lambda)$ and $\eta=0$,
$xe-x^2/(2T)-2\bar h\lambda xe=-x^2/(2T)$, and Lemma~\ref{ad:lem:energy} gives
the identity. The right side is at most
$D/(2\lambda)-k\,\E T+\E e_0^2/(2\lambda H)$ and $\E T>0$. For the supremum
take $x=ze$ and the constant $T=z\sqrt{U(z)/\kappa}$ with $U(z)=D/(2\lambda z)$:
the error is a stable Ornstein--Uhlenbeck type process with
$\E e_t^2\to U(z)$, and the payoff is
$z(U(z)-\sqrt{\kappa U(z)})=D/(2\lambda)-\sqrt{\kappa Dz/(2\lambda)}$, which
tends to $D/(2\lambda)$ as $z\downarrow0$.
\end{proof}

This is the reason for the restriction $N\ge2$ when $a=0$ in the theorem
on competition and entry of Chapter~\ref{sec:cap}. The nonexistence
holds in the class of all adapted order rates.

\begin{proposition}[silent market]\label{ad:prop:lambda0}
Let $\lambda=0$ and $a>0$, so that $\eta=a$, $D=\Sigma$ and
$U(0)=V_0=\Sigma/(2a)$. For every order rate and every deterministic constant
$T>0$,
\[
 \frac1H\,\E\int_0^H\Bigl(x_te_t-\frac{x_t^2}{2T}-kT\Bigr)dt
 =\frac T2\bigl(\av{e^2}_H-\kappa\bigr)-\frac{\av{(x-Te)^2}_H}{2T},
 \qquad \av{e^2}_H\to V_0 .
\]
If $V_0>\kappa$ the payoff is unbounded over deviations. If $V_0\le\kappa$
no deviation with a deterministic constant capacity has a positive
payoff.
\end{proposition}

\begin{proof}
The identity is $xe-x^2/(2T)=Te^2/2-(x-Te)^2/(2T)$. With $\lambda=0$ the
error does not depend on $x$, and
$\E e_t^2=e^{-2at}\E e_0^2+V_0(1-e^{-2at})$. Take $x=Te$ and let
$T\to\infty$ in the first case. In the second case the limit superior
of the right side is at most $T(V_0-\kappa)/2\le0$.
\end{proof}

\subsection{What is and is not established}\label{ad:sec:scope}

\begin{enumerate}
\item \emph{Established.} Against the frozen price rule and the rivals'
frozen linear feedback, the Law IV rule $x_i=b_ie$ with capacity $T_i$ is
optimal among all non-anticipating square-integrable order rates combined
with any capacity committed at time zero: constant, random through a private
device, or a deterministic schedule. The bound holds on every finite horizon
up to the constant $\E e_0^2/(2\lambda)$, with an exact loss formula, and for
every martingale fundamental with bracket $\Sigma t$. The best response is
unique up to deviations of vanishing mean-square average.
\item \emph{Sharp boundary.} Capacity adapted to the state defeats the
profile (Proposition~\ref{ad:prop:reactive}). Foresight of $M$ or $W$ is
excluded by definition and the proof fails without that exclusion
(Remark~\ref{ad:rem:uses}).
\item \emph{Not addressed.} Equilibria outside the stationary linear class
are not excluded: the corollary shows that the linear profile is an
equilibrium against all deviations, and that it is the only linear one. The
rivals respond through the feedback rule $b_je$, which is the closed-loop
convention of Chapter~\ref{sec:cap}; an open-loop convention is a
different game. The
market maker is Bayesian on the equilibrium path only, as in all equilibria
of this type. For a non-Gaussian martingale $M$ the best-response theorem
holds verbatim, but the linear price rule is then the best linear predictor
and not the conditional expectation, so Corollary~\ref{ad:cor:nash} is stated
for the Gaussian market.
\item \emph{General random schedules.} Theorem~\ref{ad:thm:B} is proved for
deterministic schedules and countable $\cF_0$-measurable mixtures of them.
An $\cF_0$-measurable schedule with uncountably many values requires in
addition the measurability of the Riccati path in $\omega$. This case
is not proved here. Theorem~\ref{ad:thm:A} covers arbitrary
$\cF_0$-measurable constant capacities.
\item \emph{Reactive capacity.} With capacity adapted to the state the
equilibrium is not characterized; the best response to a linear price rule
is the barrier policy of Theorem~\ref{la:thm:br}.
Proposition~\ref{ad:prop:reactive} gives a lower bound for the gain,
and Theorem~\ref{dy:thm:sc} gives the corresponding linear Gaussian
profile for $N=1$.
\end{enumerate}
\par\endgroup

% ===== module fr2 =====
\begingroup
\providecommand{\E}{}\renewcommand{\E}{\mathbb E}
\providecommand{\R}{}\renewcommand{\R}{\mathbb R}
\providecommand{\F}{}\renewcommand{\F}{\mathcal F}
\providecommand{\G}{}\renewcommand{\G}{\mathcal G}
\providecommand{\Pp}{}\renewcommand{\Pp}{\mathbb P}
\providecommand{\Q}{}\renewcommand{\Q}{\mathbb Q}
\providecommand{\X}{}\renewcommand{\X}{\mathfrak X}
\providecommand{\conc}{}\renewcommand{\conc}{\operatorname{conc}}
\providecommand{\hb}{}\renewcommand{\hb}{\bar h}
\section{An analytic two-contact concavification of the capacity bound}\label{mod:fr2}

The continuum bound for variable capacity (Section~\ref{sec:cap-continuum})
is stated at one benchmark, $\sigma_z=\Sigma=1$, $a=1/4$, $k=1/10$,
for caps $4.7434165\le B\le9$, and its proof is computer-assisted. It
contains two assertions of different strength. The weaker one is that
the capped surplus $H_B$ lies below the common tangent $L_B$ of two
of its branches and that $L_B$ is the concave majorant of $H_B$
between the contacts. The stronger one is the existence of an
increasing concave storage function $G_B$ whose multiplier, with
entropy coefficient $1/B$, certifies the bound.

This section proves the weaker assertion for all
$(\sigma_z,\Sigma,a,k)$ with $\Sigma>4ak$ and every cap above the
threshold $c(2k)/(2k)$, by an argument that uses only the concavity of
three explicit branches (Proposition~\ref{fr2:P:HB},
Theorem~\ref{fr2:T:conc}). The benchmark lower limit $4.7434165$ is
this threshold, $\sqrt{22.5}$, rounded up. With the multiplier of the
theorem the deterministic storage bound follows for every cap
(Corollary~\ref{fr2:C:det}). The whole problem depends on two
dimensionless groups (Proposition~\ref{fr2:P:scale}), so the
computer-assisted theorem already covers a two-parameter family of
markets. For the stronger assertion, Proposition~\ref{fr2:P:rigid}
shows that the multiplier is forced at both contacts and derives a
necessary condition for a concave storage function, and
Theorem~\ref{fr2:T:sharp} proves analytically, for all
$\theta=4ak/\Sigma\in[0,1)$ and all kinked caps
$\beta=2kB/(\sigma_z\sqrt\Sigma)>\sqrt{1-\theta}$, that a concave
differentiable storage function with entropy coefficient
$\sigma_z^2/B$ exists if and only if $\beta\le\beta^\dagger(\theta)$,
giving $\beta^\dagger(\theta)$ in closed form and constructing an
increasing $C^1$ concave storage function throughout
$(\sqrt{1-\theta},\beta^\dagger(\theta)]$. At the benchmark
$\theta=1/10$ this covers caps up to
$B^\dagger=5\beta^\dagger(1/10)=9.0164302059\ldots$
(Remark~\ref{fr2:N:bdagger}), superseding the computer-assisted proof
on $[4.7434165,9]$ and confirming that $B=9$ lies close to the sharp
limit of the statement itself. A certificate
with a larger entropy coefficient exists on every interval that stays
away from $V_0$ (Proposition~\ref{fr2:P:free}); its extension to the
tail is open (Remark~\ref{fr2:R:tail}). The concave majorant as
the value of a problem over distributions of a state variable is the
device of \citet{kamenicagentzkow2011}; it is used here as a tool. A
targeted literature search found no earlier treatment of the capped
capacity problem, of the single crossings of Theorem~\ref{fr2:T:cross}
or of the closed form of $\beta^\dagger(\theta)$ in
Theorem~\ref{fr2:T:sharp}. They are specific to this model and, to our
knowledge, new.

\subsection{Closed form, common tangent and scaling}

Notation is that of Section~\ref{sec:cap-continuum}: $r=2k$ (written $\kappa$
in Section~\ref{mod:ad}), $A(V)=\Sigma-2aV$,
$c(V)=\sigma_z\sqrt{A(V)}$, $V_0=\Sigma/(2a)$ ($=\infty$ if $a=0$),
$\Phi(V)=c(V)(1-\sqrt{r/V})$, $T^*(V)=c(V)/\sqrt{rV}$, and for a cap
$B>0$
\[
 g_V(y)=\sup_{0<T\le B}\Big\{\sigma_z\sqrt y-kT-\frac{\sigma_z^2y}{2TV}\Big\},
 \quad h_V=\conc_yg_V,\quad H_B(V)=h_V(A(V)),
\]
$g_0=\sigma_z^2/(2rB)$, $y_0(V)=rVB^2/\sigma_z^2$,
$y_c=r^2B^2/\sigma_z^2$. Assume $\Sigma>4ak$, that is $r<V_0$.
Throughout, $V\in(0,V_0)$. In this section $h_V$ is the concave
majorant in $y$, $\eta$ is the entropy coefficient of the storage
function, $T^*(V)$ is the unconstrained optimal capacity at the
stationary rate $y=A(V)$, and $G$ denotes a storage function. These
letters differ from their use in Section~\ref{mod:ad}.

\begin{proposition}[closed form and piecewise concavity]\label{fr2:P:HB}
Put $H_l(V)=g_0(1-r/V)A(V)$ and
$H_c(V)=c(V)-kB-\sigma_z^2A(V)/(2BV)$.
\begin{enumerate}[label=(\roman*)]
\item For $V<r$: $H_B=H_l$ where $c(V)\le rB$, and $H_B=H_c$ where
 $c(V)>rB$. For $V\ge r$: $H_B=\Phi$ where $T^*(V)\le B$, and
 $H_B=H_c$ where $T^*(V)>B$. In all cases $H_B\le H_l$ on $(0,r]$ and
 $H_B\le\Phi$ on $[r,V_0)$.
\item $H_l$, $H_c$ and $\Phi|_{[r,V_0)}$ are strictly concave, and
 $H_B$ is continuously differentiable across each switch between two
 branches other than the point $V=r$.
\item $H_B$ is concave on $(0,r]$ and on $[r,V_0)$, with
 $H_B(r)=0$ when $B\ge T^*(r)$.
\item If $B\le T^*(r)=c(r)/r$, then $H_B$ is concave and $C^1$ on
 $(0,V_0)$. If $B>c(r)/r$, then
 \[
  H_B'(r-)=\frac{c(r)^2}{2r^2B}<\frac{c(r)}{2r}=H_B'(r+),
 \]
 so $H_B$ has a convex kink at $r$ and is not concave.
\end{enumerate}
\end{proposition}
\begin{proof}
(i) is the rate envelope lemma of Section~\ref{sec:cap-continuum} evaluated at $y=A(V)$:
the uncapped branch applies when $A(V)\le y_0(V)$, which is
$T^*(V)\le B$, and for $V<r$ the chord applies when $A(V)\le y_c$,
which is $c(V)\le rB$. For $V<r$ the chord $y\mapsto g_0(1-r/V)y$ is
tangent to the concave capped branch at $y_c$, hence majorises it, so
$h_V(y)\le g_0(1-r/V)y$ for all $y$. For $V\ge r$,
$g_V(y)\le\sigma_z\sqrt y(1-\sqrt{r/V})$, the value with the cap
removed, and the right side is concave in $y$.

(ii) $H_l=g_0(\Sigma+2ar-2aV-r\Sigma/V)$ has
$H_l''=-2g_0r\Sigma/V^3$. In $H_c$ the term $c(V)$ is concave and
$-\sigma_z^2A/(2BV)=-(\sigma_z^2/2B)(\Sigma/V-2a)$ is strictly concave.
For $\Phi=c(V)-\sigma_z\sqrt r\,\sqrt{\Sigma/V-2a}$ a direct
computation gives
\[
 \Phi''(V)=-\frac{\sigma_z}{A(V)^{3/2}}
 \Big[a^2+\frac{\sqrt r\,\Sigma\,(3\Sigma-8aV)}{4V^{5/2}}\Big].
\]
The function $(3\Sigma-8aV)V^{-5/2}$ has derivative
$V^{-7/2}(12aV-\tfrac{15}2\Sigma)<0$ on $(0,V_0]$, so the bracket is at
least its value at $V_0$, which is $a^2(1-\sqrt{r/V_0})>0$; for $a=0$
the bracket is $3\sqrt r\Sigma^2/(4V^{5/2})>0$. At a switch between
$H_l$ and $H_c$ one has $c(V)=rB$ and
$H_l'-H_c'=\sigma_za/\sqrt A-\sigma_z^2a/(rB)=0$. At a switch between
$\Phi$ and $H_c$ one has $A=y_0$ and the two branches of $g_V$ meet
with equal derivatives in $y$ and in $V$.

(iii) follows from (i) and (ii): a $C^1$ function that is concave on
adjacent intervals is concave on their union.

(iv) If $B<T^*(r)$ then $c(r)>rB$ and $H_B=H_c$ on a neighbourhood of
$r$, so no kink arises. If $B>T^*(r)$, then $c(r)<rB$, so
$H_B=H_l$ on a left neighbourhood of $r$, and $H_B=\Phi$ on $[r,V_0)$
because $T^*$ is decreasing; further $H_l'(r)=g_0A(r)/r
=c(r)^2/(2r^2B)$ and $\Phi'(r)=\sigma_z\sqrt{A(r)}/(2r)=c(r)/(2r)$,
and the first is smaller. If $B=T^*(r)$, then $H_B=H_c$ to the left of
$r$ and $H_B=\Phi$ to the right, the point $r$ is a switch of both
kinds, $H_c'(r)=H_l'(r)$ by (ii), and the two displayed slopes agree,
so $H_B$ is $C^1$ and concave.
\end{proof}

\begin{theorem}[two-contact concavification, general parameters]\label{fr2:T:conc}
Let $\sigma_z,\Sigma,k>0$, $a\ge0$, $\Sigma>4ak$ and $B>c(r)/r$. There
are unique $u_B<r<w_B$ and a unique affine function
$L_B(V)=d_B+\ell_BV$ that is tangent to the left branch of $H_B$ at
$u_B$ and to $\Phi$ at $w_B$. Moreover
$c(r)^2/(2r^2B)<\ell_B<c(r)/(2r)$, and
\[
 H_B\le L_B\ \text{ on }(0,V_0),\qquad
 \conc_VH_B=\begin{cases}L_B&\text{on }[u_B,w_B],\\
 H_B&\text{elsewhere},\end{cases}
\]
with $H_B<L_B$ on $(u_B,w_B)$. In multiplier form: with
$q^*(V)$ the slope of $h_V$ at $A(V)$,
\[
 \sup_{y\ge0}\{g_V(y)+q^*(V)(A(V)-y)\}=H_B(V)\le L_B(V)
 \quad\text{for all }V,
\]
with equality in the last inequality exactly at $u_B$ and $w_B$. If
$c(u_B)\le rB$ the left contact lies on $H_l$, and $L_B$ is then the
common tangent of $H_l$ and $\Phi$ used in Section~\ref{sec:cap-continuum};
otherwise it lies on $H_c$.
\end{theorem}
\begin{proof}
Write $H_-$ for $H_B$ on $(0,r]$ and $s_-=H_-'(r-)$, $s_+=\Phi'(r+)$,
so $0<s_-<s_+$ by Proposition~\ref{fr2:P:HB}(iv). $H_-'$ decreases
strictly from $+\infty$ at $0$ to $s_-$, and $\Phi'$ decreases
strictly on $[r,V_0)$ from $s_+$ to $-\infty$ if $a>0$ and to $0$ if
$a=0$. For $\ell\in(s_-,s_+)$ let $u(\ell)<r<w(\ell)$ be the points
with $H_-'(u)=\ell=\Phi'(w)$, and
$\Delta(\ell)=[H_-(u)-\ell u]-[\Phi(w)-\ell w]$, the difference of the
intercepts of the two tangents of slope $\ell$. By the envelope
theorem $\Delta'(\ell)=w(\ell)-u(\ell)>0$. As $\ell\downarrow s_-$,
$u\to r$ and the first bracket tends to $-s_-r$, while the second is
the maximum of $\Phi(V)-\ell V$ over $V\ge r$ and exceeds its value
$-\ell r$ at $r$; hence $\Delta<0$ near $s_-$. Symmetrically
$\Delta>0$ near $s_+$. So $\Delta$ has a unique zero $\ell_B$, which
gives $u_B,w_B,d_B$.

A tangent line of a concave function majorises it on its whole
interval. Hence $L_B\ge H_-$ on $(0,r]$ and $L_B\ge\Phi=H_B$ on
$[r,V_0)$, strictly away from the contact points by strict concavity.
An affine majorant bounds the concave majorant, and every concave
majorant lies above the chord between $(u_B,H_B(u_B))$ and
$(w_B,H_B(w_B))$, which is $L_B$. For $V<u_B$ the tangent to $H_-$ at
$V$ has slope above $\ell_B$ and lies above $L_B$ at $u_B$, hence
above $L_B\ge H_B$ on $[u_B,V_0)$; so it is a majorant touching at
$V$, and symmetrically for $V>w_B$. The multiplier statement is
Fenchel duality for the concave function $h_V$:
$\sup_y\{h_V(y)-qy\}=h_V(A)-qA$ exactly when $q$ is a supergradient of
$h_V$ at $A$, and $g_V$ and $h_V$ have the same conjugate. The
function $h_V$ is differentiable on $(0,\infty)$, because its branches
join with equal derivatives by the rate envelope lemma, so the
supergradient at $A(V)>0$ is the derivative.
\end{proof}

At the benchmark the left contact lies on $H_l$ for every cap
examined: a numerical check in the companion repository finds
$c(u_B)<rB$ for $B$ between the threshold and $40$, with
$(u_B,w_B)=(0.168858,0.236078)$ at $B=9$.

\begin{corollary}[deterministic storage bound for every cap]\label{fr2:C:det}
Let $\sigma_z,\Sigma,k,B>0$, $a\ge0$ and $\Sigma>4ak$. Let
$t_1>0$ and let $V:[0,t_1]\to(0,V_0)$ be absolutely continuous with
$\dot V_t=A(V_t)-y_t$ for almost every $t$, where $y\ge0$ is
measurable, and let $T_t\in(0,B]$ be a measurable capacity, with zero
capacity and zero surplus allowed where $y_t=0$. Let $Q$ be a
primitive of $q^*$ on $(0,V_0)$, let $V_{\rm in}$ be the initial point
of the path and $\bar V=t_1^{-1}\int_0^{t_1}V_t\,dt$.
Then $\inf Q>-\infty$ and
\[
 \frac1{t_1}\int_0^{t_1}\Big(\sigma_z\sqrt{y_t}-kT_t
 -\frac{\sigma_z^2y_t}{2T_tV_t}\Big)dt
 \le(\conc_VH_B)(\bar V)+\frac{Q(V_{\rm in})-\inf Q}{t_1}.
\]
Here $\conc_VH_B=H_B$ if $B\le c(r)/r$, and $\conc_VH_B$ is
given by Theorem~\ref{fr2:T:conc} if $B>c(r)/r$; in the latter case
the right side is at most $L_B(\bar V)+(Q(V_{\rm in})-\inf Q)/t_1$.
\end{corollary}
\begin{proof}
The integrand is at most $g_{V_t}(y_t)\le h_{V_t}(y_t)$, and by
concavity of $h_V$ in $y$,
$h_V(y)\le h_V(A(V))+q^*(V)(y-A(V))$. Along the path this is
$H_B(V_t)-q^*(V_t)\dot V_t$. The multiplier $q^*$ is continuous on
$(0,V_0)$: it is given by the three expressions in the proof of
Proposition~\ref{fr2:P:free}, which agree at the switches (for
$B\le c(r)/r$ the capped expression holds on both sides of $r$). The
path takes values in a compact subset of $(0,V_0)$, so $Q\circ V$ is
absolutely continuous with derivative $q^*(V_t)\dot V_t$, and
\[
 \int_0^{t_1}\Big(\sigma_z\sqrt{y_t}-kT_t-\frac{\sigma_z^2y_t}{2T_tV_t}\Big)dt
 \le\int_0^{t_1}H_B(V_t)\,dt+Q(V_{\rm in})-Q(V_{t_1}).
\]
Near zero $q^*<0$, because both $g_0(1-r/V)$ and
$\sigma_z/(2\sqrt{A})-\sigma_z^2/(2BV)$ are negative for small $V$, so
$Q$ decreases there. On $[r,V_0)$ either $q^*=q_i\ge0$, or the capped
expression applies on an interval $[r,V_\times]$ with $V_\times<V_0$
and $q^*=q_i\ge0$ beyond it, so $Q$ is nondecreasing near $V_0$. Hence
$\inf Q>-\infty$. Finally $H_B\le\conc_VH_B$, and Jensen's inequality
for the concave function $\conc_VH_B$ on the interval $(0,V_0)$ gives
$t_1^{-1}\int_0^{t_1}(\conc_VH_B)(V_t)\,dt\le(\conc_VH_B)(\bar V)$. For
$B\le c(r)/r$ the function $H_B$ is concave by
Proposition~\ref{fr2:P:HB}(iv).
\end{proof}

The bound of Corollary~\ref{fr2:C:det} is the one described in the
remark on the scope of the bound in Section~\ref{sec:cap-continuum}, now for
every cap and all parameters, and without a concave storage function:
for the deterministic dynamics the multiplier $q^*$ suffices. A
concave storage function is needed only for the extension to a
stochastic posterior, which Section~\ref{sec:cap-continuum} does not claim.

\begin{proposition}[two dimensionless groups]\label{fr2:P:scale}
Put $\theta=4ak/\Sigma\in[0,1)$ and
$\beta=2kB/(\sigma_z\sqrt\Sigma)$. With $V=rv$, $y=\Sigma\tilde y$,
$T=\tau\sigma_z\sqrt\Sigma/r$ and profits in units of
$\sigma_z\sqrt\Sigma$,
\[
 \frac{g_V(y)}{\sigma_z\sqrt\Sigma}
 =\sup_{0<\tau\le\beta}\Big\{\sqrt{\tilde y}-\frac\tau2
 -\frac{\tilde y}{2\tau v}\Big\},\qquad
 \frac{A(V)}{\Sigma}=1-\theta v,
\]
and the storage inequality of Section~\ref{sec:cap-continuum} with entropy
coefficient $\eta=\sigma_z^2/B$ is invariant when the multiplier is
measured in units of $\sigma_z/\sqrt\Sigma$. Consequently $u_B/r$,
$w_B/r$, $\ell_Br/(\sigma_z\sqrt\Sigma)$, $d_B/(\sigma_z\sqrt\Sigma)$
and the validity of the continuum theorem of Section~\ref{sec:cap-continuum},
read with $\eta=\sigma_z^2/B$, depend on $(\sigma_z,\Sigma,a,k,B)$
only through $(\theta,\beta)$. The kink threshold is
$\beta>\sqrt{1-\theta}$. The benchmark is $\theta=1/10$ and
$\beta=B/5$, and the computer-assisted theorem therefore holds for
all $(\sigma_z,\Sigma,a,k)$ with $4ak/\Sigma=1/10$ and
$0.9486833\le\beta\le1.8$.
\end{proposition}
\begin{proof}
Substitution: $kT=\sigma_z\sqrt\Sigma\,\tau/2$ and
$\sigma_z^2y/(2TV)=\sigma_z\sqrt\Sigma\,\tilde y/(2\tau v)$. With
$q=(\sigma_z/\sqrt\Sigma)\tilde q$ one has
$q(A-y)=\sigma_z\sqrt\Sigma\,\tilde q(1-\theta v-\tilde y)$ and
$\eta/(2V)=(\sigma_z/\sqrt\Sigma)/(2\beta v)$. A storage function
transforms as $G(V)=\sigma_zr\,\tilde G(V/r)/\sqrt\Sigma$, so that
$G'(V)=(\sigma_z/\sqrt\Sigma)\tilde G'(v)$; monotonicity, concavity
and continuous differentiability are preserved. The threshold is
$B>c(r)/r=\sigma_z\sqrt{\Sigma(1-\theta)}/r$. At the benchmark
$r/(\sigma_z\sqrt\Sigma)=1/5$.
\end{proof}

\subsection{The concave storage certificate}

The continuum theorem of Section~\ref{sec:cap-continuum} asserts more than the
concavification: an increasing concave $C^1$ function $G_B$ such that
the multiplier $q=G_B'-\eta/(2V)$ satisfies
$R_B(V)=\sup_y\{g_V(y)+q(V)(A(V)-y)\}\le L_B(V)$. For general
parameters the natural coefficient is $\eta=\sigma_z^2/B$, which equals
$1/B$ at the benchmark; with it, $g_0(1-r/V)+\eta/(2V)=g_0$ on the
chord region. Write $q_i(V)=\sigma_z(1-\sqrt{r/V})/(2\sqrt{A(V)})$ and
$\gamma_\eta(V)=q_i(V)+\eta/(2V)$.

\begin{proposition}[contact rigidity]\label{fr2:P:rigid}
Let $B>c(r)/r$, $c(u_B)<rB$, $\eta\ge0$, and let $G$ be differentiable
with $\sup_y\{g_V(y)+(G'(V)-\eta/(2V))(A(V)-y)\}\le L_B(V)$ at
$V=u_B$ and $V=w_B$. Then
\[
 G'(u_B)=g_0\Big(1-\frac r{u_B}\Big)+\frac\eta{2u_B},\qquad
 G'(w_B)=\gamma_\eta(w_B).
\]
A concave $G$ therefore requires
\begin{equation}\label{fr2:eq:nec}
 \frac\eta2\Big(\frac1{u_B}-\frac1{w_B}\Big)\ \ge\
 q_i(w_B)-g_0\Big(1-\frac r{u_B}\Big)\ >0 .
\end{equation}
For $\eta=\sigma_z^2/B$ this is $\gamma_\eta(w_B)\le g_0$. For every
$B$ at which \eqref{fr2:eq:nec} fails, no concave differentiable
storage function with entropy coefficient $\eta$ satisfies the
inequality of the continuum theorem, whatever its form between the
contacts.
\end{proposition}
\begin{proof}
For every $q$, $\sup_y\{g_V(y)+q(A-y)\}\ge h_V(A)=H_B(V)$ with
equality only if $q$ is a supergradient of $h_V$ at $A(V)$. At the
contacts $H_B=L_B$, so equality is forced. At $w_B>r$ one has
$T^*(w_B)<B$, so $h_{w_B}=g_{w_B}$ is differentiable at
$A(w_B)\in(0,y_0)$ with derivative $q_i(w_B)$. At $u_B$,
$0<A(u_B)<y_c$ and $h_{u_B}$ is linear near $A(u_B)$ with slope
$g_0(1-r/u_B)$. Monotonicity of $G'$ between $u_B<w_B$ gives
\eqref{fr2:eq:nec}; the right side is positive because $q_i(w_B)>0$ and
the left slope $g_0(1-r/u_B)$ is negative. With $\eta=\sigma_z^2/B$
the left derivative is $g_0(1-r/u_B)+g_0r/u_B=g_0$.
\end{proof}

\subsubsection*{Single crossing and sharp range of the fixed-coefficient certificate}

By Proposition~\ref{fr2:P:scale} we work in the scaled coordinates
$\sigma_z=\Sigma=1$ and $r=2k=1$, with $\theta=4ak/\Sigma\in[0,1)$ and
$\beta=2kB/(\sigma_z\sqrt\Sigma)>\sqrt{1-\theta}$. For $v>0$ and
$y\ge0$, write $A(v)=1-\theta v$,
$g_v(y)=\sup_{0<\tau\le\beta}\{\sqrt y-\tau/2-y/(2\tau v)\}$,
$V_0=1/\theta$ ($=\infty$ if $\theta=0$), $g_0=1/(2\beta)$, and on
$[1,V_0)$ put $p(v)=1-v^{-1/2}$, $\Phi(v)=\sqrt{A(v)}\,p(v)$,
$q_i(v)=p(v)/(2\sqrt{A(v)})$ and $\gamma(v)=q_i(v)+1/(2\beta v)$. On
$(0,1]$ the left branches are $H_l(v)=g_0(1-1/v)A(v)$ and
$H_c(v)=\sqrt{A(v)}-\beta/2-A(v)/(2\beta v)$, so $H_-$ equals $H_c$
where $\sqrt{A(v)}>\beta$ and $H_l$ elsewhere on $(0,1]$, while the
common tangent $L(v)=d+\ell v$ touches $H_-$ at $u=u_B/r<1$ and $\Phi$
at $w=w_B/r>1$, with $\ell<\Phi'(1)=\sqrt{1-\theta}/2$. The certificate
with entropy coefficient $1/\beta$ (corresponding to
$\eta=\sigma_z^2/B$) is an increasing concave $C^1$ function $G$ on
$(0,\infty)$ satisfying
\begin{equation}\label{fr2:eq:cert}
 R(v):=\sup_{y\ge0}\Bigl\{g_v(y)+\Bigl(G'(v)-\frac1{2\beta v}\Bigr)(A(v)-y)\Bigr\}\le L(v)
 \qquad(v>0).
\end{equation}

\begin{theorem}[sharp range of the certificate]\label{fr2:T:sharp}
For every $\theta\in[0,1)$ there is
$\beta^\dagger(\theta)\in(\sqrt{1-\theta},2\sqrt{1-\theta})$ such that,
for $\beta>\sqrt{1-\theta}$, a concave differentiable $G$ satisfying
\eqref{fr2:eq:cert} exists if and only if $\beta\le\beta^\dagger(\theta)$.
When it exists, $G$ may be chosen increasing and $C^1$. Moreover
\begin{equation}\label{fr2:eq:closed}
 \beta^\dagger=\frac{2\sqrt{s^2-1}\,(s+1)}{s\,(1+s-s^2)},\qquad
 \theta=\frac{1}{s^2}\Bigl(1-\frac{4(s^2-1)}{(1+s-s^2)^2}\Bigr),
\end{equation}
where $s=\sqrt w$ at $\beta=\beta^\dagger$ runs over $(1,s_0]$ and
$s_0$ is the unique root in $(1,3/2)$ of $s^4-2s^3-5s^2+2s+5=0$. The
map $s\mapsto\theta$ is a decreasing bijection onto $[0,1)$. The ratio
$\beta^\dagger/\sqrt{1-\theta}$ decreases strictly in $\theta$, from
$1+1/s_0=1.9127\ldots$ at $\theta=0$ to $4/\sqrt5$ as
$\theta\uparrow1$.
\end{theorem}

\begin{lemma}[the left contact is never on the capped branch]\label{fr2:L:left}
For all $\beta>\sqrt{1-\theta}$ one has $\sqrt{A(u)}<\beta$, so
$H_-=H_l$ near $u$.
\end{lemma}
\begin{proof}
If $\beta\ge1$ there is nothing to prove. Otherwise $H_-$ switches
branch at $x=(1-\beta^2)/\theta\in(0,1)$, where
$\beta=\sqrt{1-\theta x}$ and $H_-'(x)=H_l'(x)=(x^{-2}-\theta)/(2\beta)$.
Since $\sqrt{1-\theta}<\beta$,
\[
 1-\theta x^2-\beta x^2\sqrt{1-\theta}\ \ge\ 1-\theta x^2-x^2(1-\theta x)
 =(1-x)(1+x-\theta x^2)>0,
\]
that is $H_-'(x)>\sqrt{1-\theta}/2>\ell=H_-'(u)$. As $H_-'$ decreases
strictly, $u>x$.
\end{proof}

\begin{lemma}[the right contact moves monotonically]\label{fr2:L:mono}
$w=w(\beta)$ is continuous and strictly increasing on
$(\sqrt{1-\theta},\infty)$, and $w\to1$ as
$\beta\downarrow\sqrt{1-\theta}$.
\end{lemma}
\begin{proof}
For a slope $\ell$ let $u(\ell),w(\ell)$ be the points with $H_-'=\ell$
and $\Phi'=\ell$, and put
$\Delta(\ell,\beta)=[H_-(u)-\ell u]-[\Phi(w)-\ell w]$. The common slope
solves $\Delta=0$. Here $\partial_\ell\Delta=w-u>0$ and, by
Lemma~\ref{fr2:L:left},
$\partial_\beta\Delta=\partial_\beta H_l(u)=(1-\theta u)(1/u-1)/(2\beta^2)>0$.
Hence $\ell$ is strictly decreasing in $\beta$, and
$w=(\Phi')^{-1}(\ell)$ is strictly increasing. The slope lies between
$H_-'(1)=(1-\theta)/(2\beta)$ and $\sqrt{1-\theta}/2$, and both ends
coincide as $\beta\downarrow\sqrt{1-\theta}$, so $w\to1$.
\end{proof}

\begin{theorem}[single crossings]\label{fr2:T:cross}
The function $\beta\mapsto\gamma(w(\beta))-g_0$ changes sign exactly
once on $(\sqrt{1-\theta},\infty)$, from negative to positive, at a
point $\beta^\dagger\in(\sqrt{1-\theta},2\sqrt{1-\theta})$. The
function $\beta\mapsto g_0-q_i(w(\beta))$ changes sign exactly once,
from positive to negative.
\end{theorem}
\begin{proof}
With $s=\sqrt w$ and $1-1/w=p(w)(1+1/s)$,
\[
 \gamma(w)-g_0=\frac{p(w)}{2\beta\sqrt{A(w)}}\bigl(\beta-F(w)\bigr),\qquad
 F(w)=\sqrt{1-\theta w}\,\bigl(1+w^{-1/2}\bigr).
\]
$F$ is strictly decreasing and $w(\beta)$ strictly increasing, so
$\beta-F(w(\beta))$ is strictly increasing. Its limit at
$\sqrt{1-\theta}$ is $-\sqrt{1-\theta}$, and at
$\beta=2\sqrt{1-\theta}=F(1)$ it equals $F(1)-F(w)>0$. For the second
function, $g_0-q_i(w)=(1-\beta p(w)/\sqrt{A(w)})/(2\beta)$, and
$\beta p(w)/\sqrt{A(w)}$ increases strictly from $0$ to $\infty$.
\end{proof}

By Proposition~\ref{fr2:P:rigid} and Lemma~\ref{fr2:L:left},
concavity of $G$ requires $\gamma(w)\le g_0$, so no concave
differentiable $G$ satisfies \eqref{fr2:eq:cert} when
$\beta>\beta^\dagger$.

For sufficiency, let first $\beta<\beta^\dagger$. By direct
differentiation, with $s=\sqrt v$ and $d=s-1$,
\begin{equation}\label{fr2:eq:qi}
 v^2\gamma'(v)=\frac{s\,(A+(1-A)d)}{4A^{3/2}}-\frac1{2\beta}.
\end{equation}
The first term increases strictly to $\infty$ on $[1,V_0)$: its
derivative in $s$ is a positive multiple of
$1+4x(s-1)-x^2s\ge1+x(3s-4)>0$, where $x=\theta s^2\in[0,1)$. At $v=1$
the right side is negative because $\beta<2\sqrt{1-\theta}$. Hence
$\gamma$ decreases strictly to a unique minimum at some $z>1$ and
increases afterwards, with $\gamma(1)=g_0$. Set $w_*=\max(w,z)$,
$m=\gamma(w_*)$, and choose $v_1\in(1,z]$ with $\gamma(v_1)=m$ (so
$v_1=z$ if $w\le z$, while if $w>z$ then $m<g_0$ by
Theorem~\ref{fr2:T:cross} and $v_1\in(1,z)$ exists). Define
\begin{equation}\label{fr2:eq:G}
 G'(v)=\begin{cases}g_0,&0<v\le1,\\ \gamma(v),&1\le v\le v_1,\\ m,&v\ge v_1,\end{cases}
\end{equation}
which is continuous, positive and nonincreasing.

For $v\le1$ the multiplier is $g_0(1-1/v)\le0$, the slope of the linear
part of the concave majorant of $g_v$, so $R=H_l\le L$ because $L$ is
tangent to the concave function $H_l$ on $(0,\infty)$ at $u$. For
$1\le v\le v_1$ the multiplier is $q_i(v)$, the supremum is attained at
$y=A(v)\le\beta^2v$, and $R=\Phi\le L$.

For $v>v_1$, put $q=m-1/(2\beta v)$ and $\mu=2\beta m\le1$. Since
$\mu=\beta p(v_1)/\sqrt{A(v_1)}+1/v_1$ and
$\beta^2>1-\theta\ge A(v_1)/v_1$, we have $\mu\sqrt{v_1}>1$. Therefore
$q>0$ and, for $v\ge v_1$, the stationary point $\sqrt y=p/(2q)$
satisfies $\sqrt y<\beta s$ (since $\mu s\ge\mu\sqrt{v_1}>1$). Thus
\begin{equation}\label{fr2:eq:id}
 R=qA+\frac{p^2}{4q}\quad(v\ge v_1),\qquad
 R-\Phi=\frac{A\,(q-q_i)^2}{q}\quad(v_1\le v<V_0),
\end{equation}
with $\kappa:=p/(2q\beta s)=(s-1)/(\mu s^2-1)\in(0,1)$.

\begin{lemma}[one change of curvature]\label{fr2:L:curv}
On $v>v_1$ one has $v^3R''(v)=\beta f(s)-1/\beta$, where
\[
 f(s)=s^2\kappa\Bigl[\frac{(\kappa-\frac12)^2}{d}+\kappa-\frac34\Bigr]
\]
is strictly decreasing. Hence $R''$ changes sign at most once on
$(v_1,\infty)$, from positive to negative.
\end{lemma}
\begin{proof}
Differentiating \eqref{fr2:eq:id} with $\mu$ fixed gives
$d\kappa/ds=\kappa(1-d-2\kappa)/(sd)$, and with
$h=\kappa-\frac12\in(-\frac12,\frac12)$,
\[
 f'(s)=-\frac{s\kappa}{d^2}\,P,\qquad
 P=6h^2\kappa+\Bigl(6h^2+\frac32h\Bigr)d+\frac34d^2 .
\]
If $h\notin(-\frac14,0)$ every term of $P$ is nonnegative and the last
is positive; if $h\in(-\frac14,0)$, $P$ is quadratic in $d$ with
positive leading coefficient and discriminant
$h^2(36h^2-\frac{27}4)<0$. Thus $P>0$.
\end{proof}

\begin{lemma}[curvature at the last point of contact]\label{fr2:L:atw}
$R''(w_*)\le0$ (one-sided from the right if $w_*=v_1$).
\end{lemma}
\begin{proof}
If $w\le z$, then $w_*=z$, and in \eqref{fr2:eq:id} the difference
$q-q_i=m-\gamma$ vanishes together with its derivative at $z$, so
$R''(z)=\Phi''(z)<0$. If $w>z$, then $q=q_i$ at $w$, so
$\kappa=\sqrt A/(\beta s)$ with $A=A(w)$, $s=\sqrt w$, and by
Lemma~\ref{fr2:L:curv} we must show
\begin{equation}\label{fr2:eq:key}
 A\Bigl[1+\frac{(\kappa-\frac12)^2/d-\frac34}{\kappa}\Bigr]\le1 .
\end{equation}
Here $\beta\le F(w)$ reads $\kappa\ge1/(s+1)$, and $\gamma'(w)>0$ reads
$A+(1-A)d>2A\kappa$ by \eqref{fr2:eq:qi}. If $\kappa\le\frac12$, the
first gives $\frac12-\kappa\le d/(2(d+2))$, so
$(\kappa-\frac12)^2/d\le d/(4(d+2)^2)<\frac34$ while $A\le1$. If
$\kappa>\frac12$, the second gives $0<\kappa-\frac12<(1-A)d/(2A)$, so
$A(\kappa-\frac12)^2/d\le(1-A)(\kappa-\frac12)/2\le(1-A)\kappa$, giving
\eqref{fr2:eq:key}.
\end{proof}

\begin{proof}[Proof of Theorem~\ref{fr2:T:sharp}]
Necessity follows from Proposition~\ref{fr2:P:rigid},
Lemma~\ref{fr2:L:left} and Theorem~\ref{fr2:T:cross}. For sufficiency
at $\beta<\beta^\dagger$, set $D=L-R$ on $[v_1,\infty)$. By
Lemmas~\ref{fr2:L:curv} and~\ref{fr2:L:atw}, $D''\ge0$ on
$[w_*,\infty)$. If $w\le z$, then $w_*=z=v_1$, $D(z)=L(z)-\Phi(z)\ge0$
and $D'(z)=\ell-\Phi'(z)\ge0$ since $z\ge w$, so $D\ge0$ on
$[v_1,\infty)$. If $w>z$, then $w_*=w$, and \eqref{fr2:eq:id} gives
$D(w)=D'(w)=0$, so $D\ge0$ on $[w,\infty)$; on $[v_1,w]$,
Lemma~\ref{fr2:L:curv} implies that $D'$ first decreases and then
increases, so $D'\le\max\{D'(v_1),D'(w)\}=0$ because
$D'(v_1)=\ell-\Phi'(v_1)<0$, whence $D\ge D(w)=0$. By continuity of
$L$, $z$, $w$, $m$, $v_1$ and $R(v)$ in $\beta$, \eqref{fr2:eq:cert}
persists at $\beta=\beta^\dagger$, where $v_1=1$ and $m=g_0$.

For the closed form \eqref{fr2:eq:closed}, at $\beta=\beta^\dagger$ one
has $\beta=F(w)$. The tangent to $H_l$ at $u$ gives
$L(1)=(1-u)^2/(2\beta u^2)$ and $2\beta\ell=u^{-2}-\theta$, hence
\begin{equation}\label{fr2:eq:tan}
 \sqrt{2\beta\ell+\theta}=1+\sqrt{2\beta L(1)}.
\end{equation}
From the right contact, $\ell=\Phi'(w)$ and $L(1)=\Phi(w)-(w-1)\Phi'(w)$.
Substituting $\theta=(1-A)/s^2$, $\beta=\sqrt A\,(s+1)/s$ and
$Q=\sqrt{1+sA/(s+1)}$ yields $2\beta\ell+\theta=(1+sA)/s^4$ and
$\sqrt{2\beta L(1)}=(s^2-1)Q/s^2$, so \eqref{fr2:eq:tan} reads
$\sqrt{1+sA}=s^2+(s^2-1)Q$. Using $1+sA=(s+1)Q^2-s$, squaring and
dividing by $s+1$ gives
$KQ^2-2s^2(s-1)Q-s(s^2-s+1)=0$ with
$K=1-(s-1)^2(s+1)=s(1+s-s^2)$. Here $K>0$ (otherwise
$(s-1)\sqrt{s+1}\ge1$ and
$s^2+(s^2-1)Q>(s-1)Q\sqrt{s+1}\cdot\frac{s+1}{s+1}\ge\sqrt{1+sA}$,
contradicting $\sqrt{1+sA}=s^2+(s^2-1)Q$), so the positive root is
$Q=(s^2-s+1)/(1+s-s^2)$ and $A=(Q^2-1)(s+1)/s=4(s^2-1)/(1+s-s^2)^2$,
giving \eqref{fr2:eq:closed}. On $(1,3/2)$ the polynomial $1+s-s^2$ is
positive with derivative $1-2s<0$, so $A(s)$ increases strictly from
$0$ at $s=1$ to $\infty$ as $s\uparrow(1+\sqrt5)/2$, crossing $1$ at
the unique root $s_0=1.0956123120\ldots\in(1,3/2)$ of
$(1+s-s^2)^2-4(s^2-1)=s^4-2s^3-5s^2+2s+5=0$. Consequently
$\theta=(1-A)/s^2$ decreases strictly from $1$ to $0$ on $(1,s_0]$, and
$(\beta^\dagger)^2/(1-\theta)=4(s+1)^2/[4+(1+s-s^2)^2]$ increases
strictly in $s$ from $16/5$ as $s\downarrow1$ to $(1+1/s_0)^2$ at
$s=s_0$.
\end{proof}

\begin{remark}[the benchmark limit]\label{fr2:N:bdagger}
At the benchmark $\theta=1/10$ ($B=5\beta$, $\eta=1/B$),
\eqref{fr2:eq:closed} gives $s=1.0866895760\ldots$,
$\beta^\dagger(1/10)=1.8032860412\ldots$ and
$B^\dagger=5\beta^\dagger(1/10)=9.0164302059\ldots$, while the unique
zero of $g_0-q_i(w_B)$ (Theorem~\ref{fr2:T:cross}) lies at
$B=26.8698859342\ldots$, matching the constants of
Section~\ref{sec:cap-continuum}. Theorem~\ref{fr2:T:sharp} proves the
certificate without interval arithmetic on the entire kinked benchmark
range $\sqrt{22.5}<B\le B^\dagger$, where the computer-assisted check of
Section~\ref{sec:cap-continuum} stopped at $B=9$. Condition
\eqref{fr2:eq:nec} can still be met above $\beta^\dagger(\theta)$ by choosing
a larger entropy coefficient $\eta'>\sigma_z^2/B$, and then the
multiplier $q^*$ yields a certificate on every interval that stays away
from $V_0$.
\end{remark}

\begin{proposition}[certificate with a free entropy coefficient]\label{fr2:P:free}
Let $B>c(r)/r$, $r<V_b<V_0$, let $q^*$ be the multiplier of
Theorem~\ref{fr2:T:conc}, and
\[
 \eta_*(V_b)=\sup\{2V^2(q^*)'(V):0<V\le V_b,\ V\ne r,\ c(V)\ne rB\}.
\]
Then $\sigma_z^2/B\le\eta_*(V_b)<\infty$, and for every
$\eta'\ge\eta_*(V_b)$ the function $G'=q^*+\eta'/(2V)$ is continuous,
positive and nonincreasing on $(0,V_b]$. Its primitive $G$ is
increasing, concave and $C^1$ there, and
\[
 \sup_{y\ge0}\Big\{g_V(y)+\Big(G'(V)-\frac{\eta'}{2V}\Big)(A(V)-y)\Big\}
 =H_B(V)\le L_B(V)\qquad(0<V\le V_b),
\]
with equality exactly at $u_B$ and $w_B$ when $V_b\ge w_B$.
\end{proposition}
\begin{proof}
The multiplier is $g_0(1-r/V)$ on the chord region,
$\sigma_z/(2\sqrt A)-\sigma_z^2/(2BV)$ on the capped region and $q_i$
on $[r,V_0)$; these agree at the switches ($q^*=g_0(1-r/V)$ where
$c(V)=rB$ and $q^*=0$ at $r$), so $q^*$ is continuous and piecewise
$C^1$. One computes
$2V^2(q^*)'=\sigma_z^2/B$ on the chord region,
$\sigma_z^2/B+\sigma_zaV^2/A^{3/2}$ on the capped region, and
$\sigma_z\sqrt{rV}/(2\sqrt A)+\sigma_zaV^2(1-\sqrt{r/V})/A^{3/2}$ on
$[r,V_b]$, all bounded for $V_b<V_0$. Then
$(G')'=(q^*)'-\eta'/(2V^2)\le0$ piecewise, and
$G'\ge G'(V_b)=q_i(V_b)+\eta'/(2V_b)>0$. The displayed identity is
Theorem~\ref{fr2:T:conc}.
\end{proof}

\begin{remark}[the tail and what remains open]\label{fr2:R:tail}
Proposition~\ref{fr2:P:free} cannot be extended to $V_b=V_0$ when $a>0$,
because $q_i'$ is unbounded there, and when $a=0$ the quantity
$2V^2q_i'$ grows like $\sqrt V$. Continuing $G'$ as the constant
$G'(V_b)$ beyond $V_b$ keeps $G$ concave and leaves a single
one-variable inequality for each parameter point,
\[
 \sup_{y\ge0}\Big\{g_V(y)+\Big(G'(V_b)-\frac{\eta'}{2V}\Big)(A(V)-y)\Big\}
 \le L_B(V)\qquad(V_b<V<V_0),
\]
for which $qA(V)+\sigma_z^2(1-\sqrt{r/V})^2/(4q)\le L_B(V)$ with
$q=G'(V_b)-\eta'/(2V)>0$ is sufficient, because for $V\ge r$ the
function $g_V$ is at most its value with the cap removed. At the
benchmark with $V_b=2w_B$ and $\eta'=\eta_*(V_b)$, a numerical check in
the companion repository finds the left side below the right by at
least $0.17$ on the grid examined, for each of seven values of $B$
between $5$ and $40$. This is numerical evidence, and not a proof,
that with a free entropy coefficient a concave certificate exists
beyond $B=9$. A proof of the tail inequality for all $(\theta,\beta)$
is open. For the deterministic dynamics $\dot V=A(V)-y$ concavity of
$G$ is not needed (Corollary~\ref{fr2:C:det}).
\end{remark}
\par\endgroup

\chapter{The secret audit date}\label{app:secret_audit}

Chapter~\ref{sec:timing} leaves the value of a bounded sanction
conditioned on order flow and on a noisy mark taken at a date unknown
to the trader as a numerical bracket at one calibration
(Certificate~5.22), with three questions open: whether the weak
minimax inequality of Theorem~5.20 is an equality, whether the
deterrence gain $\mathfrak D_H(v,C)$ of Definition~5.18 has a limit as
$H\to\infty$, and what can be said for parameters other than the
benchmark. This appendix answers the first two and gives analytic
bounds for the third. It also extends Theorem~5.14 to gain schedules
that are piecewise constant in time and depend on past order flow.

The results, all under Assumption~5.4, are the following.
\begin{enumerate}
\item \emph{Strong duality} (Theorems~\ref{sa:thm:duality} and
 \ref{sa:thm:saddle}). At every finite horizon the deterrence gain
 equals the infimum over admissible deviations of payoff shortfall plus
 bond size times detectability. An optimal bond exists and is a
 likelihood-ratio test, charged at the cap, against a least favourable
 element of the closure of the set of attainable pairs (payoff, record
 law). Whether that element is generated by an admissible strategy is
 not decided.
\item \emph{Mispricing identity} (Theorem~\ref{sa:thm:identity}). For
 every admissible strategy, the gain over the recommended strategy
 equals $J'(v)$ times the excess integrated mean-square mispricing,
 minus a quadratic control cost, up to a terminal term and a transient
 term that are bounded uniformly in $H$. The squared mark residual at
 the secret date is an unbiased observation of that second moment plus
 $\tau^2$. The unbounded quadratic bond of
 Corollary~\ref{sa:cor:quadratic}, which lies outside the class of
 Definition~5.18 for every $C$, therefore leaves a rent of order $1/H$
 per unit time.
\item \emph{Analytic bounds for all parameters}
 (Theorems~\ref{sa:thm:residual}, \ref{sa:thm:small}, \ref{sa:thm:upper},
 \ref{ml:thm:upper} and \ref{ml:thm:lower}). The long-run deterrence
 gain is positive and at least linear in $C-C_{\mathrm{flow}}(v)$ for
 $C>C_{\mathrm{flow}}(v)$, approaches $G(v)$ exponentially fast in $C$,
 is strictly below $G(v)$ for $C$ below an explicit threshold, and is
 strictly negative for $C$ below a second explicit threshold
 (Theorem~\ref{ml:thm:zero}).
\item \emph{Existence of the limit} (Theorem~\ref{ml:thm:limit}).
 $\lim_{H\to\infty}\mathfrak D_H(v,C)$ exists for every $C\ge0$, and so
 does the limit of the infimum over a compact interval of $v$. The
 one-sided rate that the existence proof gives has a constant of order
 $10^4$ at the benchmark (Remark~\ref{ml:rem:read}).
 Section~\ref{tk:sec} sharpens the gluing argument and obtains
 $\mathfrak D_\infty\ge\mathfrak D_h-\mathsf K_{\mathrm{tr}}/h$ with a
 constant that evaluates to about $1.1$ at the benchmark
 (Theorem~\ref{tk:thm:main}, Numerical result~\ref{tk:num:K}). No
 finite-horizon value $\mathfrak D_h$ has been computed, and the
 analytic finite-horizon bounds pass to the limit directly, so this
 transfer is conditional and yields no new number for the limit
 (Remark~\ref{tk:rem:scope}).
\item \emph{A two-account bond} (Theorem~\ref{ob:thm:main}). A bond
 with an all-or-nothing flow account and a test of one smoothed mark
 residual guarantees, in the limit and against all admissible
 strategies, the expectation of an infimal convolution minus the charge
 on the recommended path. At the benchmark this lower bound is
 certified in outward-rounded interval arithmetic to be at least
 $0.0073977$ (Certificate~\ref{ob:num:bench}, taking
 Theorem~\ref{ob:thm:main} as given), above the earlier certified lower
 endpoint $0.0048387$ of Certificate~5.22.
\item \emph{Adapted gains} (Theorem~\ref{sa:thm:adapted}).
 Theorem~5.14 holds, with the same constants, for step schedules whose
 value on each grid interval is a Borel function of the order-flow path
 up to the left endpoint, when the variance constraint holds on every
 path.
\end{enumerate}
The statements in this appendix are theorems with proofs. Where
numbers at the benchmark calibration are quoted outside
Certificate~\ref{ob:num:bench}, they are evaluations
of the closed forms in ordinary floating point, and each passage says
so; they are not interval certificates. Certificate~\ref{ob:num:bench}
encloses the right-hand side of Theorem~\ref{ob:thm:main} at the
benchmark in outward-rounded interval arithmetic, taking the theorem as
given; the other interval certificates on this subject are those of
Section~\ref{sec:timing:cert}, and no theorem here depends on them.
The exact value of the limit, an explicit optimal bond, a sharp
bracket valid for all parameters, and a rate of convergence in the
horizon in the reverse direction remain open
(Remarks~\ref{ml:rem:status}, \ref{tk:rem:scope}
and~\ref{ob:rem:status}).

Optimal enforcement and insider-trading penalties in Kyle-type markets
are studied by \citet{demarzofishmanhagerty1998},
\citet{carrecollindufresnegabriel2022}, \citet{cetin2025} and
\citet{qiaoxia2026}. The
proofs below combine classical tools from convex composite-testing
duality \citep{cvitanickaratzas2001}, inspection games
\citep{avenhausvonstengelzamir2002} and the subadditivity lemma of
\citet{fekete1923}, applied here to the joint flow-and-mark record with
explicit block-gluing bounds.

% ===== module sa =====
\begingroup
\providecommand{\E}{}\renewcommand{\E}{\mathbb E}
\providecommand{\R}{}\renewcommand{\R}{\mathbb R}
\providecommand{\TV}{}\renewcommand{\TV}{\operatorname{TV}}
\providecommand{\KL}{}\renewcommand{\KL}{\operatorname{KL}}
\providecommand{\cA}{}\renewcommand{\cA}{\mathcal A}
\providecommand{\cF}{}\renewcommand{\cF}{\mathcal F}
\providecommand{\cG}{}\renewcommand{\cG}{\mathcal G}
\providecommand{\cK}{}\renewcommand{\cK}{\mathcal K}
\providecommand{\fD}{}\renewcommand{\fD}{\mathfrak D}
\providecommand{\Rsb}{}\renewcommand{\Rsb}{R^{\mathrm{sb}}}
\providecommand{\uv}{}\renewcommand{\uv}{\underline v}
\section{Strong duality, the mispricing identity and adapted gain schedules}\label{mod:sa}

This section treats the single bond of Definition~5.18 at a fixed
horizon $H$ and then explicit bonds as $H\to\infty$.
Section~\ref{sa:sec:duality} proves the minimax equality and the form
of an optimal bond. Section~\ref{sa:sec:identity} proves the mispricing
identity. Section~\ref{sa:sec:bonds} gives two explicit bonds with
bounds on the best response over all admissible strategies, and an
upper bound from the invisible family. Section~\ref{sa:sec:adapted}
returns to the terminal mark of Theorem~5.14 and admits gain schedules
that depend on past order flow.

\subsection{Setting and conventions}\label{sa:sec:setting}

All objects are those of Chapter~\ref{sec:timing}: the market of
Definition~5.1, the functions $A,l_u,b_u,J$, the maximiser $w$ of $J$
(Lemma~5.3), the standing Assumption~5.4, the constants $h$,
$C_{\mathrm{flow}}(v)$, $K_v$, $K_w$, $K_0(v)$, $\beta_v$ and the
single-bond problem of Definition~5.18: constant gain $l\equiv l_v$, audit date $S$ uniform
on $(0,H)$ and unobserved by the trader, audit record
$\cA=(Q_{[0,H]},S,Y_S)$ with $Y_S=\mu_S+\tau\zeta$, $\tau>0$, bonds
$F=\varphi(\cA)$ with $0\le F\le HC$,
\[
 g_H(x)=\frac{\Pi(x;l_v)-\Pi(x^0;l_v)}{H},\qquad
 \Phi_H(F)=\sup_x\Bigl[g_H(x)-\frac{\E_xF-\E_0F}{H}\Bigr],\qquad
 \Rsb_H=\inf_F\Phi_H(F),
\]
and $\fD_H(v,C)=G(v)-\Rsb_H(v,C)$. Definition~5.18 imposes no
participation constraint and no sign on $\fD_H$; the name deterrence
gain is kept also where $\fD_H<0$ (Theorem~\ref{ml:thm:zero}). For an
interval $[t_0,t_1]\subset[0,H]$ write
\[
 \Pi_{[t_0,t_1]}(x)=\E\int_{t_0}^{t_1}\Bigl[x_t(\mu_t-p_t)
 -\frac{x_t^2}{2T}-kT\Bigr]dt,\qquad \Pi_H(x)=\Pi_{[0,H]}(x)=\Pi(x;l_v).
\]
Write $\cG$ for the filtration
generated by $(\mu_0,W^\mu,W^z)$ and the trader's randomisation;
$W^\mu,W^z$ are $\cG$-Brownian motions. Throughout, $P_x$ is the law
of the audit record under an admissible $x$, and $P_0=P_{x^0}$.

\begin{convention}[randomisation]\label{sa:conv:rand}
The independent randomisation of Definition~5.1 is a random variable
$\xi$, uniform on $[0,1]$, measurable at time $0$ and independent of
$(\mu_0,W^\mu,W^z,\zeta,S)$.
\end{convention}

Under Convention~\ref{sa:conv:rand} the set of admissible strategies is
closed under mixtures: if $x^1,x^2,\dots$ are admissible and $\lambda$
is a probability vector, split $\xi$ into two independent uniform
variables $(\xi',\xi'')$ by a Borel isomorphism, draw an index $I$ with
law $\lambda$ from $\xi'$, and play $x^I$ with $\xi''$ as its
randomisation. The resulting strategy $x^\lambda$ is admissible when
$\sum_i\lambda_i\E\int_0^H(x^i_t)^2dt<\infty$, and
\begin{equation}\label{sa:eq:mix}
 g_H(x^\lambda)=\sum_i\lambda_ig_H(x^i),\qquad
 P_{x^\lambda}=\sum_i\lambda_iP_{x^i},
\end{equation}
because both sides are expectations conditional on $I$. Without the
convention, every statement below holds with ``admissible strategy''
replaced by ``finitely supported mixture of admissible strategies'', as
in Theorem~5.20.

Three residual processes are used. For the reference gain $l_w$,
$y=\mu-m$ as in Section~\ref{sec:timing:charge}. For the posted gain $l_v$,
\[
 d_t=\mu_t-p_t,\qquad p=l_vU ,
\]
is the \emph{mispricing}. Constants attached to a variance level
$u\in\{v,w\}$:
\[
 \kappa_u=a+l_ub_u,\qquad s_u^2=\Sigma+\sigma^2l_u^2,\qquad
 q_v=\frac{1-b_v/T}{2l_v},\qquad
 \Gamma_v=\frac{\kappa_v^2\,v}{T\,l_v^2},\qquad c_v=\frac{s_v^2}{Tl_v^2}.
\]
Since $\Sigma=\sigma^2l_u^2+2au$ and $l_ub_uu=\sigma^2l_u^2$,
\begin{equation}\label{sa:eq:statvar}
 \frac{s_u^2}{2\kappa_u}=u,\qquad\text{hence}\qquad
 \Gamma_v=\frac{c_v\kappa_v}{2}.
\end{equation}
$\gamma_u$ denotes the centred Gaussian law with variance $u$. Three
letters differ from their use elsewhere in the book. In
Section~\ref{sa:sec:duality}, $\lambda$ is a probability vector on
strategies and $\Lambda$ the set of such vectors; $\lambda_1$ in
Section~\ref{sa:sec:bonds} is a principal eigenvalue and $\Lambda_w$ a
gradient bound; none of them is a price-impact coefficient. The letter
$\kappa$ with a subscript is a mean-reversion rate of a residual, and
$\bar\kappa$ in Theorem~\ref{sa:thm:upper} is a Lipschitz constant.

\subsection{Strong duality for the single bond}\label{sa:sec:duality}

Let $\nu$ be the law of the audit record when the trader does not
trade, $x\equiv0$. Under $\nu$ the path $Q/\sigma$ is a Brownian
motion, $S$ is uniform, and given $(Q,S)=(q,t)$ the mark is
$N(0,\operatorname{Var}\mu_t+\tau^2)$.

\begin{lemma}[domination and entropy]\label{sa:lem:dom}
For every admissible $x$,
\[
 P_x\ll\nu\qquad\text{and}\qquad
 \KL(P_x\Vert\nu)\le\frac1{2\sigma^2}\,\E\int_0^Hx_t^2\,dt .
\]
Moreover $P_0$ and $\nu$ are equivalent.
\end{lemma}

\begin{proof}
Let $\tau_n=\inf\{t:\int_0^tx_r^2dr\ge n\}\wedge H$,
$x^n=x\mathbf 1_{[0,\tau_n]}$ and $Q^n=\int x^n\,dt+\sigma W^z$. By
Novikov's criterion
$Z_n=\exp(-\int_0^H\sigma^{-1}x^n\,dW^z-\frac12\int_0^H\sigma^{-2}
(x^n)^2dt)$ has mean one. Under $d\tilde P_n=Z_n\,dP$ the pair
$(W^\mu,Q^n/\sigma)$ is a two-dimensional $\cG$-Brownian motion,
independent of $\cG_0$, and the law of $\cG_0$ is unchanged. Hence the
$\tilde P_n$-law of $\Theta^n=(\mu_0,W^\mu,Q^n)$ is the $P$-law of
$(\mu_0,W^\mu,\sigma W^z)$, call it $\varrho$. By the data-processing
inequality,
\[
 \KL\bigl(\operatorname{Law}_P(\Theta^n)\,\Vert\,\varrho\bigr)
 \le\KL(P\Vert\tilde P_n)=\E[-\log Z_n]
 =\frac1{2\sigma^2}\E\int_0^H(x^n_t)^2dt
 \le\frac1{2\sigma^2}\E\int_0^Hx_t^2dt .
\]
Since $\int_0^Hx^2dt<\infty$ almost surely, $Q^n=Q$ on
$\{\tau_n=H\}$, whose probability tends to one; so $\Theta^n\to
\Theta=(\mu_0,W^\mu,Q)$ in probability and, by lower semicontinuity of
relative entropy under weak convergence, the same bound holds for
$\operatorname{Law}_P(\Theta)$. The audit record is the same
measurable function of $(\Theta,S,\zeta)$ under $P$ as under the
no-trade model, and $(S,\zeta)$ is independent of $\Theta$ with the
same law in both. A second application of data processing gives the
claim. Finally, under $x^0$ the path $Q/\sigma$ is a Brownian motion
(Lemma~5.8), $(\mu_t,Q_{[0,H]})$ is jointly Gaussian and $\zeta$ is
independent of it, so the mark given $(Q,S)=(q,t)$ is Gaussian with
variance at least $\tau^2>0$, as under $\nu$. The laws of $(Q,S)$
agree, so $P_0$ and $\nu$ have a strictly positive mutual density.
\end{proof}

Write $f_x=dP_x/d\nu$ and $f_0=dP_0/d\nu$. Then
$\TV(P_x,P_0)=\Vert(f_x-f_0)^+\Vert_{L^1(\nu)}$, and a bond is an
element of
\[
 \mathcal B_C=\bigl\{\varphi\in L^\infty(\nu):0\le\varphi\le HC\bigr\};
\]
by Lemma~\ref{sa:lem:dom}, $\E_xF=\int\varphi f_x\,d\nu$ depends only on
the $\nu$-class of $\varphi$.

\begin{lemma}[energy of near-optimal deviations]\label{sa:lem:energy}
Let $M\ge0$. Every admissible $x$ with $g_H(x)\ge-M$ satisfies
\[
 \E\int_0^H\hat e_t^2\,dt\le
 2T\bigl[H\bigl(G(v)+C_{\mathrm{flow}}(v)+M\bigr)+hv_0+K_v\bigr]
 =:\mathsf E_H(M),\qquad \hat e=x-b_wy,
\]
and
$\E\int_0^Hx_t^2dt\le\bigl(2+6b_w^2l_w^2/\kappa_w^2\bigr)\mathsf E_H(M)
+6b_w^2\bigl(v_0/(2\kappa_w)+Hw\bigr)$.
\end{lemma}

\begin{proof}
Take expectations in the charge identity of Theorem~5.6 with $p=l_vU$,
and use Proposition~5.7(i):
$\Pi(x;l_v)\le HJ(w)+hv_0+C_{\mathrm{flow}}(v)H
-\frac1{2T}\E\int_0^H\hat e^2dt$. By Corollary~5.10,
$\Pi(x;l_v)\ge\Pi(x^0;l_v)-MH\ge HJ(v)-K_v-MH$. Subtracting gives the
first bound. For the second, $dy=(-\kappa_wy-l_w\hat e)\,dt
+\sqrt\Sigma\,dW^\mu-l_w\sigma\,dW^z$, so $y_t$ is the sum of
$e^{-\kappa_wt}\mu_0$, an Ornstein--Uhlenbeck integral with variance
at most $s_w^2/(2\kappa_w)=w$, and
$-l_w\int_0^te^{-\kappa_w(t-r)}\hat e_rdr$. Young's inequality bounds
the $L^2(dt)$ norm of the last term by $(l_w/\kappa_w)$ times that of
$\hat e$. Hence
$\E\int_0^Hy^2dt\le3[v_0/(2\kappa_w)+Hw+(l_w/\kappa_w)^2
\E\int_0^H\hat e^2dt]$, and $x^2\le2\hat e^2+2b_w^2y^2$.
\end{proof}

\begin{theorem}[strong duality]\label{sa:thm:duality}
Let Assumption~5.4 and Convention~\ref{sa:conv:rand} hold. For every
$H>0$ and $C\ge0$,
\begin{equation}\label{sa:eq:duality}
 \Rsb_H(v,C)=\min_{F\in\cF_H(C)}\Phi_H(F)
 =\sup_{x\ \mathrm{admissible}}\Bigl[g_H(x)-C\,\TV(P_x,P_0)\Bigr],
\end{equation}
and therefore
\begin{equation}\label{sa:eq:dualityD}
 \fD_H(v,C)=\inf_{x\ \mathrm{admissible}}\Bigl[\bigl(G(v)-g_H(x)\bigr)
 +C\,\TV(P_x,P_0)\Bigr].
\end{equation}
The minimum over bonds is attained. The supremum over deviations need
not be attained by an admissible strategy
(Theorem~\ref{sa:thm:saddle} and Remark~\ref{sa:rem:attain}). The
inequality \eqref{eq:vt:weak} of Theorem~5.20 is thus an equality after
taking the infimum over $\lambda$. Without
Convention~\ref{sa:conv:rand} the same equalities hold with the
supremum and the infimum taken over finitely supported mixtures of
admissible strategies.
\end{theorem}

\begin{proof}
Let $\Lambda$ be the convex set of finitely supported probability
vectors on the set of admissible strategies and put, for
$\varphi\in\mathcal B_C$ and $\lambda\in\Lambda$,
\[
 \Psi(\varphi,\lambda)=\sum_i\lambda_i\Bigl[g_H(x^i)
 -\frac1H\int\varphi\,(f_{x^i}-f_0)\,d\nu\Bigr].
\]
$\Psi$ is real valued, because $g_H(x)$ is finite for admissible $x$,
and it is affine in each argument. $\mathcal B_C$ is a convex subset of
$L^\infty(\nu)=L^1(\nu)^*$, compact in the weak-$*$ topology by the
Banach--Alaoglu theorem (it is bounded and weak-$*$ closed, and $\nu$
is a probability measure, so the duality $L^1(\nu)^*=L^\infty(\nu)$
holds), and $\varphi\mapsto\Psi(\varphi,\lambda)$ is weak-$*$ continuous
because $f_{x^i}-f_0\in L^1(\nu)$ (Lemma~\ref{sa:lem:dom}). The minimax
theorem of \citet{kneser1952}, in the form of \citet{fan1953}, applies:
it requires a compact convex subset of a Hausdorff topological vector
space on the minimising side, a convex set on the maximising side with
no topology, and a real function that is convex and lower
semicontinuous in the first variable and concave in the second. Here
the function is affine in each variable. No semicontinuity in
$\lambda$ is needed, which is why the set of deviations is not
topologised. The theorem gives
\[
 \min_{\varphi\in\mathcal B_C}\sup_{\lambda\in\Lambda}\Psi
 =\sup_{\lambda\in\Lambda}\min_{\varphi\in\mathcal B_C}\Psi .
\]
On the left, the supremum over $\lambda$ of an average equals the
supremum over admissible $x$, so the left side is
$\min_F\Phi_H(F)$; the minimum exists because $\Phi_H$ is a supremum
of weak-$*$ continuous functions. On the right, for a fixed integrable
$\rho$ the maximum of $\int\varphi\rho\,d\nu$ over $\mathcal B_C$ is
$HC\int\rho^+d\nu$, attained at $\varphi=HC\mathbf 1_{\{\rho>0\}}$.
With $\rho=\sum_i\lambda_if_{x^i}-f_0$ the right side is
$\sup_\lambda[\sum_i\lambda_ig_H(x^i)-C\,\TV(P_\lambda,P_0)]$. By
\eqref{sa:eq:mix} each mixture is an admissible strategy with the same
payoff and the same record law, so the supremum over $\Lambda$ equals
the supremum over admissible $x$, which gives \eqref{sa:eq:duality}.
Subtracting from $G(v)$ gives \eqref{sa:eq:dualityD}.
\end{proof}

\begin{theorem}[least favourable generalised deviation and the form of
an optimal bond]\label{sa:thm:saddle}
Under the hypotheses of Theorem~\ref{sa:thm:duality}, let
\[
 \cK=\bigl\{(\gamma,f_x):x\ \text{admissible},\ \gamma\le g_H(x)\bigr\}
 \subset\R\times L^1(\nu),
\]
a convex set, and let $\overline{\cK}$ be its norm closure. Then:
\begin{enumerate}
\item there is $(\gamma^*,f^*)\in\overline{\cK}$, with $f^*$ a
 probability density and
 $\KL(f^*\nu\Vert\nu)<\infty$, such that
 \[
 \Rsb_H(v,C)=\gamma^*-C\,\Vert(f^*-f_0)^+\Vert_{L^1(\nu)}
 =\max_{(\gamma,f)\in\overline{\cK}}\bigl[\gamma-C\Vert(f-f_0)^+
 \Vert_{L^1(\nu)}\bigr];
 \]
\item for every optimal bond $F^*=\varphi^*(\cA)$ and every maximiser
 $(\gamma^*,f^*)$ in (1), the pair is a saddle point of
 $\Psi(\varphi;(\gamma,f))=\gamma-H^{-1}\int\varphi(f-f_0)d\nu$ on
 $\mathcal B_C\times\overline{\cK}$, and
 \begin{equation}\label{sa:eq:bang}
 \varphi^*=HC\ \ \nu\text{-a.e. on }\{f^*>f_0\},\qquad
 \varphi^*=0\ \ \nu\text{-a.e. on }\{f^*<f_0\}.
 \end{equation}
\end{enumerate}
Off the set $\{f^*=f_0\}$, where it is not determined, an optimal bond
is therefore a likelihood-ratio test of the least favourable
generalised deviation against the recommended strategy, charged at
the cap.
\end{theorem}

\begin{proof}
Convexity of $\cK$ is \eqref{sa:eq:mix}. Let
$\mathsf V=\Rsb_H(v,C)\ge0$ and
$\Theta(\gamma,f)=\gamma-C\Vert(f-f_0)^+\Vert_1$, a concave and
norm-continuous function on $\R\times L^1(\nu)$. By
Theorem~\ref{sa:thm:duality}, $\mathsf V=\sup_{\cK}\Theta$, and by
continuity $\mathsf V=\sup_{\overline{\cK}}\Theta$. Choose admissible
$x_n$ with $\Theta(g_H(x_n),f_{x_n})\to\mathsf V$. Since
$\mathsf V\ge0$, $g_H(x_n)\ge-1$ for large $n$, so by
Lemmas~\ref{sa:lem:energy} and \ref{sa:lem:dom} the entropies
$\KL(P_{x_n}\Vert\nu)$ are bounded. Bounded entropy implies uniform
integrability of $(f_{x_n})$ (de la Vall\'ee-Poussin), hence relative
weak compactness in $L^1(\nu)$ (Dunford--Pettis). The numbers
$g_H(x_n)$ are bounded by Proposition~5.19(1). Along a subsequence
$g_H(x_n)\to\gamma^*$ and $f_{x_n}\to f^*$ weakly. The limit lies in
the weak closure of the convex set $\cK$, which equals its norm
closure by Mazur's theorem. The function $f\mapsto\Vert(f-f_0)^+\Vert_1$
is convex and norm continuous, hence weakly lower semicontinuous, so
$\Theta(\gamma^*,f^*)\ge\limsup\Theta(g_H(x_n),f_{x_n})=\mathsf V$;
the reverse inequality holds on $\overline{\cK}$. Relative entropy is
weakly lower semicontinuous, so $\KL(f^*\nu\Vert\nu)<\infty$. This is
(1).

For (2), let $\varphi^*$ be optimal. For $(\gamma,f)\in\cK$,
$\Psi(\varphi^*;(\gamma,f))\le\Phi_H(F^*)=\mathsf V$, and this
extends to $\overline{\cK}$ by continuity. For every
$\varphi\in\mathcal B_C$,
$\Psi(\varphi;(\gamma^*,f^*))\ge\gamma^*-C\Vert(f^*-f_0)^+\Vert_1
=\mathsf V$. Hence $\Psi(\varphi^*;(\gamma^*,f^*))=\mathsf V$ and
$\varphi^*$ maximises $\int\varphi(f^*-f_0)d\nu$ over
$\mathcal B_C$, which is \eqref{sa:eq:bang}.
\end{proof}

\begin{corollary}[consequences of duality]\label{sa:cor:dual}
Under the hypotheses of Theorem~\ref{sa:thm:duality}:
\begin{enumerate}
\item $C\mapsto\fD_H(v,C)$ is concave, nondecreasing and
 $1$-Lipschitz on $[0,\infty)$; if $(\gamma^*,f^*)$ is least
 favourable at $C$, then $\fD_H(v,C')\le\fD_H(v,C)
 +(C'-C)\Vert(f^*-f_0)^+\Vert_1$ for all $C'\ge0$. The marginal value
 of bond size is the detectability of a least favourable deviation.
\item For $C>0$, a number $\delta$ is a lower bound for $\fD_H(v,C)$ if and only
 if every admissible $x$ satisfies
 $\TV(P_x,P_0)\ge C^{-1}[\delta-(G(v)-g_H(x))]$. Lower bounds on the
 deterrence gain and detectability bounds for all deviations are the
 same statements.
\item $\lim_{C\to\infty}\fD_H(v,C)=G(v)-\sup\{\gamma:(\gamma,f_0)\in
 \overline{\cK}\}$: what a bond of unlimited size cannot remove is the
 gain of generalised deviations whose audit record has exactly the
 recommended law.
\end{enumerate}
\end{corollary}

\begin{proof}
(1) By \eqref{sa:eq:dualityD} and Theorem~\ref{sa:thm:saddle},
$\fD_H(v,\cdot)$ is an infimum over $\overline{\cK}$ of affine
functions of $C$ with slopes in $[0,1]$, and the function indexed by
$(\gamma^*,f^*)$ touches it at $C$. (2) is a restatement of
\eqref{sa:eq:dualityD}. (3) Monotone limit: let $(\gamma_C,f_C)$ be least
favourable at $C$. Since $\Rsb_H\ge0$ and $\gamma_C$ is bounded above
(Proposition~5.19(1)), $\Vert(f_C-f_0)^+\Vert_1=O(1/C)$; both are
probability densities, so
$\Vert f_C-f_0\Vert_1=2\Vert(f_C-f_0)^+\Vert_1\to0$. The numbers
$\gamma_C\ge\Rsb_H(v,C)\ge0$ are bounded, so along a subsequence
$\gamma_C\to\gamma_\infty$, and $(\gamma_\infty,f_0)\in\overline{\cK}$
because $\overline{\cK}$ is norm closed. Thus
$\lim_C\Rsb_H(v,C)\le\gamma_\infty$, and every
$(\gamma,f_0)\in\overline{\cK}$ gives $\Rsb_H(v,C)\ge\gamma$.
\end{proof}

\begin{remark}[what is and is not attained]\label{sa:rem:attain}
The bond side is attained. On the deviation side the supremum is
attained in $\overline{\cK}$. Whether $(\gamma^*,f^*)$ is generated by
an admissible strategy is the question whether $\cK$ is closed, that
is, whether the set of attainable pairs (payoff, record law) is closed
under the weak convergence of record densities with bounded control
energy. This is a statement about relaxed controls for the trader's
problem and is not needed for any equality above.
\end{remark}

\subsection{The mispricing identity}\label{sa:sec:identity}

\begin{theorem}[mispricing identity]\label{sa:thm:identity}
Let Assumption~5.4 hold and $l\equiv l_v$. For every admissible $x$,
with $e=x-b_vd$,
\begin{multline}\label{sa:eq:identity}
 \Pi(x;l_v)-\Pi(x^0;l_v)=J'(v)\,\E\int_0^H\bigl(d_t^2-V_t\bigr)dt
 -q_v\bigl(\E d_H^2-V_H\bigr)\\
 -\frac1{2T}\E\int_0^He_t^2\,dt+\varepsilon^0_H,
\end{multline}
where
$\varepsilon^0_H=\dfrac{\sigma^4l_v^2}{2Tv^2}\displaystyle\int_0^H
\frac{(v-V_t)^2}{V_t}dt\in\bigl[0,K_e\bigr]$,
$K_e=\dfrac{\sigma^4l_v^2(v-v_0)^2}{8aTv^2v_0}$. In particular
\begin{equation}\label{sa:eq:identity:bound}
 g_H(x)\le J'(v)\,\frac1H\E\int_0^H\bigl(d_t^2-V_t\bigr)dt
 +\frac{q_vv+K_e}{H}.
\end{equation}
\end{theorem}

\begin{proof}
From $dp=-ap\,dt+l_v\,dQ$,
$dd_t=(-ad_t-l_vx_t)\,dt+\sqrt\Sigma\,dW^\mu_t-l_v\sigma\,dW^z_t$ with
$d\langle d\rangle_t=s_v^2dt$ and $d_0=\mu_0$. It\^o's formula for
$q_vd_t^2$ and the square integrability of $d$ (variation of constants,
as in Theorem~5.6) give
\[
 q_v\bigl(\E d_H^2-v_0\bigr)=\E\int_0^H\bigl[-2aq_vd_t^2
 -2l_vq_vx_td_t+q_vs_v^2\bigr]dt .
\]
Adding this to $\E\int_0^H[x_td_t-x_t^2/(2T)]dt$ and using
$1-2l_vq_v=b_v/T$,
\[
 \E\int_0^H\Bigl[x_td_t-\frac{x_t^2}{2T}\Bigr]dt
 =\E\int_0^H\Bigl[-\frac{(x_t-b_vd_t)^2}{2T}
 +\Bigl(\frac{b_v^2}{2T}-2aq_v\Bigr)d_t^2+q_vs_v^2\Bigr]dt
 -q_v\bigl(\E d_H^2-v_0\bigr).
\]
The coefficient of $d_t^2$ is
$\frac{b_v^2}{2T}+\frac{ab_v}{l_vT}-\frac{a}{l_v}=J'(v)$, by the
computation in the proof of Theorem~5.9. Apply the identity to $x$ and
to $x^0$. For $x^0$, $\E d_t^2=V_t$ and
$x^0_t-b_vd_t=\sigma^2l_v(V_t^{-1}-v^{-1})d_t$, so
$\frac1{2T}\E\int_0^H(x^0_t-b_vd_t)^2dt=\varepsilon^0_H$. Subtracting
gives \eqref{sa:eq:identity}. Since $V_t=v-(v-v_0)e^{-2at}\ge v_0$,
$\int_0^H(v-V_t)^2/V_t\,dt\le(v-v_0)^2/(4av_0)$. Dropping the
nonpositive terms and using $V_H\le v$ gives \eqref{sa:eq:identity:bound}.
\end{proof}

\begin{corollary}[an unbounded quadratic bond leaves a rent of order
$1/H$]\label{sa:cor:quadratic}
Let $F^\infty=HJ'(v)\,(Y_S-p_S)^2$. This is a nonnegative measurable
function of the audit record that is not bounded, so
$F^\infty\notin\cF_H(C)$ for every $C$. For every admissible $x$,
\[
 \bigl[\Pi(x;l_v)-\E_xF^\infty\bigr]-\bigl[\Pi(x^0;l_v)-\E_0F^\infty
 \bigr]=-q_v\bigl(\E d_H^2-V_H\bigr)-\frac1{2T}\E\int_0^He_t^2dt
 +\varepsilon^0_H\le q_vv+K_e .
\]
Consequently
$0\le\Phi_H(F^\infty)\le(q_vv+K_e)/H$, with $\Phi_H$ extended to
unbounded nonnegative functions of the record by the same formula. The
expected charge under the recommended strategy is
$\E_0F^\infty=J'(v)\int_0^H(V_t+\tau^2)\,dt\le HJ'(v)(v+\tau^2)$.
\end{corollary}

\begin{proof}
$S$ and $\zeta$ are independent of $(\mu,Q)$ under every admissible
strategy, and $Y_S-p_S=d_S+\tau\zeta$, so
$\E_xF^\infty=J'(v)\E\int_0^H(d_t^2+\tau^2)dt<\infty$ and
$\E_0F^\infty=J'(v)\int_0^H(V_t+\tau^2)dt$. Insert in
\eqref{sa:eq:identity}, drop the nonpositive cost, and use
$q_v\ge0$, $V_H\le v$ and $\varepsilon^0_H\le K_e$. The lower bound
$\Phi_H\ge0$ is the choice $x=x^0$.
\end{proof}

\begin{remark}[reading]\label{sa:rem:reading}
Identity \eqref{sa:eq:identity} holds for every admissible strategy,
whether or not its order flow is distinguishable from the recommended
one. By \eqref{sa:eq:identity:bound}, a deviation gains at most $J'(v)$
times the excess of the time-averaged second moment of the mispricing,
up to a term of order $1/H$. The mark residual $Y_S-p_S$ at a uniform
secret date has second moment equal to that average plus $\tau^2$.
Under a known terminal date the same statistic is observed at time $H$
only, and Theorem~5.14 shows that it then carries exponentially little
evidence. With a secret date the statistic is observed without bias,
and Corollary~\ref{sa:cor:quadratic} shows that without the cap
$F\le HC$ the long-run rent of the single-bond problem is zero.
Two qualifications apply. The bond $F^\infty$ charges the recommended
strategy at the rate $J'(v)(V_t+\tau^2)$, and Definition~5.18 has no
participation constraint, so the corollary says nothing about whether
such a charge is compatible with participation. The transient term
$\varepsilon^0_H$ is present because the recommended strategy differs
from $b_vd$ while $V_t<v$.
\end{remark}

\subsection{Explicit bonds with analytic best-response bounds}
\label{sa:sec:bonds}

\subsubsection{Residual bonds of any size}

\begin{theorem}[residual bonds: a bound over all admissible
strategies]\label{sa:thm:residual}
Let Assumption~5.4 hold. Let $\psi:\R\to[0,C]$ be measurable,
$F_\psi=H\,\psi(Y_S-p_S)$, $\tilde\psi(r)=\E\psi(r+\tau\zeta)$ and
\[
 \chi(r)=J'(v)\,(r^2+\tau^2)-\tilde\psi(r).
\]
Then for every $H>0$
\begin{equation}\label{sa:eq:residual}
 \Phi_H(F_\psi)\le c_v\,\lambda_1(\chi/c_v)
 -\frac1H\int_0^H\!\!\int\chi\,d\gamma_{V_t}\,dt
 +\frac{\frac{c_v}2\log\frac v{v_0}+q_vv+K_e}{H},
\end{equation}
where
\[
 \lambda_1(V)=\sup\Bigl\{\int Vu^2\,d\gamma_v-\kappa_vv\int(u')^2
 d\gamma_v:\ u\in C_c^\infty(\R),\ \int u^2d\gamma_v=1\Bigr\},
\]
and
\begin{equation}\label{sa:eq:lsi}
 c_v\,\lambda_1(\chi/c_v)\le\Gamma_v\log\int\exp\bigl(\chi/\Gamma_v\bigr)
 d\gamma_v<\infty .
\end{equation}
Consequently
\begin{equation}\label{sa:eq:residual:limit}
 \limsup_{H\to\infty}\Rsb_H(v,C)\le\mathcal E_v(\psi):=
 \Gamma_v\log\int e^{\chi/\Gamma_v}d\gamma_v-\int\chi\,d\gamma_v ,
\end{equation}
and $\mathcal E_v(\psi)>0$ for every bounded $\psi$: equality in
Jensen's inequality would require $\tilde\psi(r)-J'(v)r^2$ to be
constant, which a bounded $\tilde\psi$ cannot satisfy. The bounds
\eqref{sa:eq:residual} and \eqref{sa:eq:residual:limit} hold against
every admissible strategy; they are upper bounds on the rent left by
$F_\psi$ and are not claimed to be attained, except at $\psi=0$
(Remark~\ref{ml:rem:zeroeig}).
\end{theorem}

\begin{proof}
\emph{Step 1: reduction to a control problem for $d$.} As in
Corollary~\ref{sa:cor:quadratic}, $\E_xF_\psi=\E\int_0^H\tilde\psi(d_t)dt
=\E\int_0^H[J'(v)(d_t^2+\tau^2)-\chi(d_t)]dt$ and
$\E_0F_\psi=\int_0^H\!\int[J'(v)(r^2+\tau^2)-\chi(r)]\gamma_{V_t}(dr)dt$.
With \eqref{sa:eq:identity},
\begin{multline}\label{sa:eq:reduction}
 \bigl[\Pi(x;l_v)-\E_xF_\psi\bigr]-\bigl[\Pi(x^0;l_v)-\E_0F_\psi\bigr]\\
 \le\E\int_0^H\Bigl[\chi(d_t)-\frac{e_t^2}{2T}\Bigr]dt
 -\int_0^H\!\!\int\chi\,d\gamma_{V_t}dt+q_vv+K_e .
\end{multline}
In terms of $e$, $dd_t=(-\kappa_vd_t-l_ve_t)\,dt+s_v\,dB_t$ with
$B=s_v^{-1}(\sqrt\Sigma W^\mu-l_v\sigma W^z)$ a $\cG$-Brownian motion,
and $\E\int_0^He^2dt<\infty$.

\emph{Step 2: the cost dominates a relative entropy.} Let $\mathsf R$
be the law on $C[0,H]$ of the Ornstein--Uhlenbeck process
$dr=-\kappa_vr\,dt+s_v\,dB$ with $r_0\sim N(0,v_0)$, and
$\mathsf P_x$ the law of the path $d$ under $x$. The argument of
Lemma~\ref{sa:lem:dom}, applied to the drift $-l_ve/s_v$ of $B$, gives
\[
 \KL(\mathsf P_x\Vert\mathsf R)\le\frac{l_v^2}{2s_v^2}\E\int_0^He_t^2dt,
 \qquad\text{that is,}\qquad
 \frac1{2T}\E\int_0^He_t^2dt\ge c_v\,\KL(\mathsf P_x\Vert\mathsf R).
\]

\emph{Step 3: variational formula.} For a measurable functional $X$
bounded below, $\E_{\mathsf P}X-c\,\KL(\mathsf P\Vert\mathsf R)\le
c\log\E_{\mathsf R}e^{X/c}$ (the Donsker--Varadhan variational
formula; \citealp[Proposition~1.4.2]{dupuisellis1997}); for $X$ unbounded above,
apply it to $X\wedge n$ and let $n\to\infty$. With
$X=\int_0^H\chi(d_t)dt\ge-HC$ and $c=c_v$,
\[
 \E\int_0^H\Bigl[\chi(d_t)-\frac{e_t^2}{2T}\Bigr]dt\le
 c_v\log\E_{\mathsf R}\exp\Bigl(\frac1{c_v}\int_0^H\chi(r_t)dt\Bigr).
\]

\emph{Step 4: Feynman--Kac bound.} The density of $N(0,v_0)$ with
respect to $\gamma_v$ is at most $\sqrt{v/v_0}$, so the last
expectation is at most $\sqrt{v/v_0}$ times the same expectation for
the stationary process. By \eqref{sa:eq:statvar} the generator
$L=\kappa_vv\,\partial^2-\kappa_vr\,\partial$ of that process is
self-adjoint in $L^2(\gamma_v)$ with
$-\langle u,Lu\rangle=\kappa_vv\int(u')^2d\gamma_v$. The function
$V_n=\min(\chi/c_v,n)$ is bounded, since $\chi\ge-C$. The Feynman--Kac operators
$T_tu(r)=\E_r[u(r_t)\exp\int_0^tV_n(r_s)ds]$ form a symmetric
semigroup with generator $L+V_n$, a bounded perturbation of $L$. Since $C_c^\infty(\R)$ is a form core
for the Ornstein--Uhlenbeck Dirichlet form, the quadratic form of
$L+V_n$ is bounded above by $\lambda_1(V_n)\le
\lambda_1(\chi/c_v)$; so $\Vert T_t\Vert\le e^{t\lambda_1(\chi/c_v)}$
and $\E_{\gamma_v}\exp\int_0^HV_n=\langle1,T_H1\rangle\le
e^{H\lambda_1(\chi/c_v)}$. Monotone convergence in $n$ gives
\[
 c_v\log\E_{\mathsf R}\exp\Bigl(\frac1{c_v}\int_0^H\chi(r_t)dt\Bigr)
 \le Hc_v\lambda_1(\chi/c_v)+\frac{c_v}2\log\frac v{v_0}.
\]
Combined with \eqref{sa:eq:reduction} this is \eqref{sa:eq:residual}.

\emph{Step 5: closed form.} The Gaussian logarithmic Sobolev
inequality \citep{gross1975} for $\gamma_v$ reads
$\int u^2\log u^2d\gamma_v\le2v\int(u')^2d\gamma_v$ when
$\int u^2d\gamma_v=1$. Hence
$\kappa_vv\int(u')^2d\gamma_v\ge\frac{\kappa_v}2\KL(u^2\gamma_v\Vert
\gamma_v)$ and, by the same variational formula,
\[
 \int Vu^2d\gamma_v-\kappa_vv\int(u')^2d\gamma_v\le
 \frac{\kappa_v}2\log\int e^{2V/\kappa_v}d\gamma_v .
\]
With $V=\chi/c_v$ and $c_v\kappa_v/2=\Gamma_v$ this is the inequality
in \eqref{sa:eq:lsi}. Finiteness: $\chi(r)\le J'(v)(r^2+\tau^2)$ and
$\int e^{J'(v)r^2/\Gamma_v}d\gamma_v<\infty$ if and only if
$2vJ'(v)<\Gamma_v$, that is, $2Tl_v^2J'(v)<\kappa_v^2$. Now
$2Tl_v^2J'(v)=l_v^2b_v^2+2al_vb_v-2aTl_v$ and
$\kappa_v^2=a^2+2al_vb_v+l_v^2b_v^2$, so
\begin{equation}\label{sa:eq:margin}
 \kappa_v^2-2Tl_v^2J'(v)=a^2+2aTl_v>0 .
\end{equation}

\emph{Step 6: the limit.} $V_t\uparrow v$, and
$r\mapsto\chi(r)$ has at most quadratic growth, so
$\int\chi\,d\gamma_{V_t}\to\int\chi\,d\gamma_v$ and the Ces\`aro mean
in \eqref{sa:eq:residual} converges. Positivity of
$\mathcal E_v(\psi)$ is Jensen's inequality.
\end{proof}

\begin{corollary}[truncated quadratic bond: full deterrence at an
exponential rate in the bond size]\label{sa:cor:trunc}
Let $\psi_C(r)=\min\{C,J'(v)r^2\}$, so that
$\chi_C(r)=\E\bigl(J'(v)(r+\tau\zeta)^2-C\bigr)^+$. Put
\[
 \omega_v=\frac1{2v}-\frac{J'(v)}{\Gamma_v}
 =\frac{a^2+2aTl_v}{2v\kappa_v^2}>0,\qquad
 \theta^*_v=\frac{\omega_v}{J'(v)\,(1+2\omega_v\tau^2)} .
\]
Then for every
$\theta\in(0,\theta^*_v)$ there is a finite constant $M_\theta$,
depending on $\theta$ and $(a,\Sigma,\sigma,T,\tau,v)$ only, with
\[
 G(v)-M_\theta e^{-\theta C}\le\liminf_{H\to\infty}\fD_H(v,C)
 \le\limsup_{H\to\infty}\fD_H(v,C)\le G(v)\qquad(C\ge0).
\]
\end{corollary}

\begin{proof}
Since $\chi_C\ge0$,
$\mathcal E_v(\psi_C)\le\Gamma_v\log\int e^{\chi_C/\Gamma_v}d\gamma_v
\le\int(e^{\chi_C/\Gamma_v}-1)\Gamma_vd\gamma_v
\le\int\chi_Ce^{\chi_C/\Gamma_v}d\gamma_v$.
With $X=J'(v)(r+\tau\zeta)^2$, $(X-C)^+\le Xe^{\theta(X-C)}$ and
$\chi_C(r)\le\E X=J'(v)(r^2+\tau^2)$, so
\[
 \mathcal E_v(\psi_C)\le e^{-\theta C}\int\E\bigl[Xe^{\theta X}\bigr]
 e^{J'(v)(r^2+\tau^2)/\Gamma_v}\gamma_v(dr)=:e^{-\theta C}M_\theta .
\]
For $2\theta J'(v)\tau^2<1$, which $\theta<\theta^*_v$ implies, $\E[Xe^{\theta X}]$ is finite and grows
like a polynomial times
$\exp\bigl(\theta J'(v)r^2/(1-2\theta J'(v)\tau^2)\bigr)$. The integral
converges if and only if
$\theta J'(v)/(1-2\theta J'(v)\tau^2)<\omega_v$, that is,
$\theta<\theta^*_v$; the formula for $\omega_v$ is \eqref{sa:eq:margin}.
The upper bound $\fD_H\le G$ is $\Rsb_H\ge0$.
\end{proof}

\subsubsection{Small bonds: a flow charge plus a threshold test}

For small $C$ the bound \eqref{sa:eq:residual:limit} exceeds $G(v)$ and
carries no information. The next construction spends
$C_{\mathrm{flow}}(v)$ on the flow charge of Proposition~5.7 and the
remainder on a threshold test of the mark against the reference filter
$m$.

\begin{lemma}[Poisson equation for the reference residual]
\label{sa:lem:poisson}
Let $\psi:\R\to[0,1]$ be measurable, $\tilde\psi(y)=\E\psi(y+\tau\zeta)$,
$\bar\psi_w=\int\tilde\psi\,d\gamma_w$ and
$L_w=\kappa_ww\,\partial^2-\kappa_wy\,\partial$. There is
$\Phi_1\in C^2(\R)$ with $\Phi_1'$ and $\Phi_1''$ bounded,
$L_w\Phi_1=\bar\psi_w-\tilde\psi$ and
\[
 \Vert\Phi_1'\Vert_\infty\le\Lambda_w:=\frac{1}{\kappa_w\sqrt{2\pi w}}
 \arcsin\sqrt{\frac{w}{w+\tau^2}}\ \le\ \min\Bigl\{
 \frac{\sqrt{\pi/2}}{2\kappa_w\sqrt w},\ \frac1{\kappa_w\tau\sqrt{2\pi}}
 \Bigr\}.
\]
\end{lemma}

\begin{proof}
Let $P_t$ be the semigroup of $L_w$. With $\xi\sim N(0,1)$ and
$\rho_t^2=w(1-e^{-2\kappa_wt})+\tau^2$,
$P_t\tilde\psi(y)=\E\psi(e^{-\kappa_wt}y+\rho_t\xi)$. Gaussian
integration by parts gives
\[
 \partial_yP_t\tilde\psi(y)=\frac{e^{-\kappa_wt}}{\rho_t}
 \E\bigl[\psi(e^{-\kappa_wt}y+\rho_t\xi)\,\xi\bigr],\qquad
 \partial_y^2P_t\tilde\psi(y)=\frac{e^{-2\kappa_wt}}{\rho_t^2}
 \E\bigl[\psi(\cdot)(\xi^2-1)\bigr].
\]
Since $0\le\psi\le1$, $|\E[\psi\xi]|=|\E[(\psi-\frac12)\xi]|\le
\frac12\E|\xi|=1/\sqrt{2\pi}$, and $|\E[\psi(\xi^2-1)]|\le1$. Both
derivatives are integrable in $t$ on $(0,\infty)$, uniformly in $y$,
because $\rho_t\ge\tau>0$; and
$|P_t\tilde\psi(y)-\bar\psi_w|\le(1+|y|)c\,e^{-\kappa_wt}$ for a
constant $c$, by the same bound on $\partial_y$ and the convergence
$\rho_t^2\to w+\tau^2$. Hence
$\Phi_1=\int_0^\infty(P_t\tilde\psi-\bar\psi_w)dt$ is $C^2$,
differentiation under the integral is legitimate, and
$L_w\Phi_1=\int_0^\infty\partial_tP_t\tilde\psi\,dt
=\bar\psi_w-\tilde\psi$. Finally, with $r=e^{-\kappa_wt}$,
\[
 \Vert\Phi_1'\Vert_\infty\le\frac1{\sqrt{2\pi}}\int_0^\infty
 \frac{e^{-\kappa_wt}}{\rho_t}dt
 =\frac1{\kappa_w\sqrt{2\pi}}\int_0^1\frac{dr}{\sqrt{w+\tau^2-wr^2}}
 =\Lambda_w .
\]
The two simpler bounds use $\arcsin\le\pi/2$ and $\rho_t\ge\tau$.
\end{proof}

\begin{theorem}[small bonds: an analytic lower bound for all
parameters]\label{sa:thm:small}
Let Assumption~5.4 hold, $\theta>0$ and
$\psi=\mathbf 1_{\{|r|>\theta\}}$. For $c\ge0$ consider
\[
 F_c=B_H^++H\,c\,\psi(Y_S-m_S),\qquad 0\le F_c\le
 H\bigl(C_{\mathrm{flow}}(v)+c\bigr),
\]
and let
\[
 \eta_0=v+\frac{(l_v-l_w)^2\sigma^2}{2a},\qquad
 \Delta_\theta=\gamma_{w+\tau^2}(|r|>\theta)-\gamma_{\eta_0+\tau^2}
 (|r|>\theta).
\]
Then $w-\eta_0=\sigma^2l_w(l_v-l_w)/a>0$, so $\Delta_\theta>0$, and
for every $H>0$
\begin{equation}\label{sa:eq:small}
 \Phi_H(F_c)\le G(v)-\Bigl[c\,\Delta_\theta-\frac{Tl_w^2\Lambda_w^2}2
 c^2\Bigr]+\frac{hv_0+K_v+c^2\Lambda_w^2/(4h)+c\Lambda_w\sqrt{v_0}}{H}
 +\frac{\beta_v}{\sqrt H}.
\end{equation}
Consequently, for every $C>C_{\mathrm{flow}}(v)$, with
$\Delta=\max_\theta\Delta_\theta=\TV(\gamma_{w+\tau^2},
\gamma_{\eta_0+\tau^2})$ and
$c^\circ=\min\{C-C_{\mathrm{flow}}(v),\,\Delta/(Tl_w^2\Lambda_w^2)\}$,
\begin{equation}\label{sa:eq:small:limit}
 \liminf_{H\to\infty}\fD_H(v,C)\ge c^\circ\Delta
 -\frac{Tl_w^2\Lambda_w^2}{2}(c^\circ)^2\ \ge\ \frac{c^\circ\Delta}2>0 .
\end{equation}
\end{theorem}

\begin{proof}
$B_H$ and $m_S$ are measurable functions of $(Q_{[0,H]},S)$, so $F_c$
is a bond, and the bounds on $F_c$ are Proposition~5.7(i).

\emph{Deviations.} Fix an admissible $x$ and put $\hat e=x-b_wy$.
Taking expectations in the charge identity of Theorem~5.6 with $p=l_vU$ and using
$B_H^+\ge B_H$,
\[
 \Pi(x;l_v)-\E_xB_H^+\le HJ(w)+hv_0-h\E y_H^2
 -\frac1{2T}\E\int_0^H\hat e_t^2dt .
\]
Since $S$ and $\zeta$ are independent of $(\mu,Q)$,
$\E_x[Hc\,\psi(Y_S-m_S)]=c\,\E\int_0^H\tilde\psi(y_t)dt$. Let
$\Phi_1$ be the function of Lemma~\ref{sa:lem:poisson}. The residual
satisfies $dy=(-\kappa_wy-l_w\hat e)\,dt+s_w\,d\hat B$ with $\hat B$ a
$\cG$-Brownian motion, and $s_w^2/2=\kappa_ww$. It\^o's formula and
the boundedness of $\Phi_1'$ give
\[
 \E\Phi_1(y_H)-\E\Phi_1(y_0)=\E\int_0^H\bigl[\bar\psi_w
 -\tilde\psi(y_t)-l_w\hat e_t\Phi_1'(y_t)\bigr]dt .
\]
Therefore
\begin{align*}
 \E\int_0^H\Bigl[\frac{\hat e_t^2}{2T}+c\tilde\psi(y_t)\Bigr]dt
 &=Hc\bar\psi_w+\E\int_0^H\Bigl[\frac{\hat e_t^2}{2T}
 -cl_w\Phi_1'(y_t)\hat e_t\Bigr]dt-c\,\E[\Phi_1(y_H)-\Phi_1(y_0)]\\
 &\ge Hc\bar\psi_w-\frac{Tl_w^2c^2\Lambda_w^2}{2}H
 -c\Lambda_w\bigl(\E|y_H|+\E|y_0|\bigr),
\end{align*}
by minimising the quadratic in $\hat e_t$ and using
$|\Phi_1'|\le\Lambda_w$ twice. Now
$-h\E y_H^2+c\Lambda_w\E|y_H|\le c^2\Lambda_w^2/(4h)$ and
$\E|y_0|\le\sqrt{v_0}$. Altogether
\[
 \Pi(x;l_v)-\E_xF_c\le HJ(w)-H\Bigl[c\bar\psi_w
 -\frac{Tl_w^2\Lambda_w^2}{2}c^2\Bigr]+hv_0
 +\frac{c^2\Lambda_w^2}{4h}+c\Lambda_w\sqrt{v_0}.
\]

\emph{Recommended strategy.} Under $x^0$, $y_t=d_t+(l_v-l_w)U_t$,
where $d_t\sim N(0,V_t)$ is independent of $\cF^Q_t$ (Lemma~5.8) and
$U_t\sim N(0,\sigma^2(1-e^{-2at})/(2a))$ is $\cF^Q_t$-measurable. So
$y_t+\tau\zeta$ is centred Gaussian with variance at most
$\eta_0+\tau^2$, and $\E_0\tilde\psi(y_t)\le\gamma_{\eta_0+\tau^2}
(|r|>\theta)$. With Proposition~5.7(iii) and Corollary~5.10,
\[
 \Pi(x^0;l_v)-\E_0F_c\ge HJ(v)-K_v-\beta_v\sqrt H
 -Hc\,\gamma_{\eta_0+\tau^2}(|r|>\theta).
\]
Since $\bar\psi_w=\gamma_{w+\tau^2}(|r|>\theta)$, subtracting and
dividing by $H$ gives \eqref{sa:eq:small}.

\emph{Constants.} From $2aw=\Sigma-\sigma^2l_w^2$ and
$2av=\Sigma-\sigma^2l_v^2$, $2a(w-\eta_0)=\sigma^2(l_v^2-l_w^2)
-\sigma^2(l_v-l_w)^2=2\sigma^2l_w(l_v-l_w)$. The total variation of
two centred Gaussians is attained by a set $\{|r|>\theta\}$. For
\eqref{sa:eq:small:limit} take $c=c^\circ$ and that $\theta$; since
$c^\circ\le\Delta/(Tl_w^2\Lambda_w^2)$, the quadratic term is at most
half of the linear one.
\end{proof}

\subsubsection{An analytic upper bound for all parameters}

\begin{theorem}[upper bound from the invisible family]\label{sa:thm:upper}
Let Assumption~5.4 hold. For $u\in[v,w]$ let $x^u$ be the strategy of
Lemma~5.8 with $\tilde l\equiv l_u$. Put
\[
 D_0=\frac{v_0}2+\tau^2,\qquad
 N=\frac{a}{\sigma^2l_w\sqrt{2\kappa_w}}
 +\frac{l_v\Sigma}{2\kappa_w^{3/2}v_0^2},\qquad
 \bar\kappa=\frac12\Bigl[\frac2{D_0^2}
 +\frac1{D_0}\Bigl(\frac{a}{2\sigma^2l_w^2}+\sigma^2N^2\Bigr)
 \Bigr]^{1/2}.
\]
Then $\TV(P_{x^u},P_0)\le\bar\kappa\,(u-v)$, and for every $C\ge0$ and
$H>0$
\begin{equation}\label{sa:eq:upper}
 \fD_H(v,C)\le\min_{u\in[v,w]}\bigl[J(w)-J(u)+C\,\bar\kappa\,(u-v)\bigr]
 +\frac{\bar K}{H},\qquad
 \bar K=\frac{\sigma^4l_v^2}{4aTv}\log\frac w{v_0}.
\end{equation}
In particular $\limsup_H\fD_H(v,C)\le C\min\{1,\bar\kappa(w-v)\}$
(the bound by $C$ uses only $\TV\le1$ at $u=w$), and if
$C<J'(v)/\bar\kappa$ then
\[
 \limsup_{H\to\infty}\fD_H(v,C)\le G(v)-\max_{u\in[v,w]}
 \bigl[J(u)-J(v)-C\bar\kappa(u-v)\bigr]<G(v).
\]
\end{theorem}

\begin{proof}
\emph{Payoff.} For $\tilde l\equiv l_u$ the variance of Lemma~5.8 is
$W^u_t=u+(v_0-u)e^{-2at}\in[v_0,u)$, and the computation of
Corollary~5.10 with $u$ in place of $v$ gives
$\Pi(x^u;l_v)\ge HJ(u)-K_u$ with
$K_u=\frac{\sigma^4l_u^2}{4aTu}\log\frac u{v_0}\le\bar K$, while
$\Pi(x^0;l_v)\le HJ(v)$. So $G(v)-g_H(x^u)\le J(w)-J(u)+\bar K/H$.

\emph{The mark given the whole path.} The audit record contains
$Q_{[0,H]}$, so for $S=t<H$ the relevant conditional law of $\mu_t$ is
the smoothing law, not the filtering law. Under $x^u$ the triple
$(\mu,m^u,Q)$ is Gaussian, $Q/\sigma$ is a Brownian motion generating
$\cF^Q$, and the error $\epsilon=\mu-m^u$ is orthogonal to $\cF^Q_t$
at time $t$ and solves
$d\epsilon=-(a+\sigma^2l_u^2/W^u)\epsilon\,dt+\sqrt\Sigma\,dW^\mu
-l_u\sigma\,dW^z$. Hence
$\E[\epsilon_t\epsilon_s]=W^u_t\exp(-\int_t^s(a+\sigma^2l_u^2/W^u_r)dr)$
for $s\ge t$, and projecting $\mu_t$ on the Gaussian space of $Q$
gives: given $Q_{[0,H]}$, $\mu_t$ is Gaussian with
\[
 \text{mean } m^u_t+\int_t^Hk^u(t,s)\,dQ_s,\qquad
 \text{variance } S^u_t=W^u_t-\sigma^2\int_t^Hk^u(t,s)^2ds,
\]
\[
 k^u(t,s)=\frac{l_u}{W^u_s}\E[\epsilon_t\epsilon_s]
 =l_u\exp\Bigl(-\int_t^s\rho^u_rdr\Bigr),\qquad
 \rho^u_r=\frac{\Sigma}{W^u_r}-a ,
\]
where the last form uses $\dot W^u=\Sigma-2aW^u-\sigma^2l_u^2$. The
case $u=v$ is the recommended strategy, with $W^v=V$ and $m^v=p$.
Since $v_0\le V_r\le W^u_r<w$,
\begin{equation}\label{sa:eq:rho}
 \rho^v_r\ge\rho^u_r\ge\frac\Sigma w-a=\kappa_w,\qquad
 0\le\rho^v_r-\rho^u_r=\frac{\Sigma(W^u_r-V_r)}{W^u_rV_r}
 \le\frac{\Sigma(u-v)}{v_0^2}.
\end{equation}

\emph{Variances.} Differentiating, $\dot S^u_t=2\rho^u_tS^u_t-\Sigma$
with $S^u_H=W^u_H$. (i) For $D=S^u-W^u/2$ one finds
$\dot D=2\rho^uD-(\Sigma-\sigma^2l_u^2)/2$ and $D_H>0$; solving
backward, $D_t>0$, so $S^u_t\ge W^u_t/2\ge v_0/2$. (ii) For
$\delta=S^u-S^v$, $\dot\delta=2\rho^u\delta-2(\rho^v-\rho^u)S^v$ with
$\delta_H=W^u_H-V_H\in[0,u-v]$. Solving backward, $\delta_t\ge0$ and,
using $S^v\le V$, $2\Sigma/W^u=2\rho^u+2a$ and \eqref{sa:eq:rho},
\[
 \delta_t\le(u-v)\Bigl[e^{-2\int_t^H\rho^u}
 +\int_t^He^{-2\int_t^s\rho^u}(2\rho^u_s+2a)\,ds\Bigr]
 \le(u-v)\Bigl(1+\frac a{\kappa_w}\Bigr)\le2(u-v).
\]

\emph{Means.} Both conditional means are functionals of the same path.
Their difference is $(l_u-l_v)U_t+\int_t^H(k^u-k^v)(t,s)\,dQ_s$, and
under the Wiener law the two terms are independent. By \eqref{sa:eq:rho},
\[
 |k^u-k^v|(t,s)\le(l_v-l_u)e^{-\kappa_w(s-t)}
 +l_v\,\frac{\Sigma(u-v)}{v_0^2}(s-t)e^{-\kappa_w(s-t)},
\]
and from $\sigma^2(l_v^2-l_u^2)=2a(u-v)$, $l_v+l_u\ge2l_w$,
$l_v-l_u\le a(u-v)/(\sigma^2l_w)$. The $L^2(ds)$ norms of
$e^{-\kappa x}$ and $xe^{-\kappa x}$ on $(0,\infty)$ are
$(2\kappa)^{-1/2}$ and $\frac12\kappa^{-3/2}$, so
$\Vert(k^u-k^v)(t,\cdot)\Vert_2\le N(u-v)$. With
$\E U_t^2\le\sigma^2/(2a)$, the mean-square difference of the means is
at most $(u-v)^2[a/(2\sigma^2l_w^2)+\sigma^2N^2]$.

\emph{Total variation.} The order flow has Wiener law under both
strategies (Lemma~5.8(2)), so by the last statement of Theorem~5.20
the total variation is the expectation over $(Q,S)$ of the total
variation between two Gaussian laws of the mark with variances
$S^u_t+\tau^2\ge S^v_t+\tau^2\ge D_0$. With
$r=(S^u_t-S^v_t)/(S^v_t+\tau^2)\in[0,2(u-v)/D_0]$, the Gaussian
entropy formula, $r-\log(1+r)\le r^2/2$, Pinsker's inequality and the
concavity of the square root give
\[
 \TV(P_{x^u},P_0)\le\Bigl[\frac14\Bigl(\frac{2(u-v)^2}{D_0^2}
 +\frac{(u-v)^2}{D_0}\Bigl(\frac{a}{2\sigma^2l_w^2}+\sigma^2N^2\Bigr)
 \Bigr)\Bigr]^{1/2}=\bar\kappa\,(u-v).
\]
Theorem~5.20 with $\lambda$ the point mass at $x^u$ gives
\eqref{sa:eq:upper}. $J$ is strictly concave (Lemma~5.3), so when
$J'(v)>C\bar\kappa$ the maximum of $J(u)-J(v)-C\bar\kappa(u-v)$ over
$[v,w]$ is positive.
\end{proof}

\begin{corollary}[two-sided scaling in all parameters]\label{sa:cor:scaling}
Under Assumption~5.4, with
$\underline{\fD}=\liminf_H\fD_H$ and $\overline{\fD}=\limsup_H\fD_H$:
\begin{enumerate}
\item (small bonds) for $C_{\mathrm{flow}}(v)<C\le C_{\mathrm{flow}}(v)
 +\Delta/(Tl_w^2\Lambda_w^2)$, with $\Delta$ and $\Lambda_w$ as in
 Theorem~\ref{sa:thm:small},
 \[
 \tfrac12\,\Delta\,\bigl(C-C_{\mathrm{flow}}(v)\bigr)\le
 \underline{\fD}(v,C)\le\overline{\fD}(v,C)\le
 \min\{1,\bar\kappa\,(w-v)\}\,C ;
 \]
\item (large bonds) for every $\theta<\theta^*_v$,
 $G(v)-M_\theta e^{-\theta C}\le\underline{\fD}(v,C)\le
 \overline{\fD}(v,C)\le G(v)$;
\item (necessary size) $\overline{\fD}(v,C)<G(v)$ whenever
 $C<J'(v)/\bar\kappa$.
\end{enumerate}
Every constant is an explicit function of
$(a,\Sigma,\sigma,T,\tau,v_0,v)$: $\Delta$ is a difference of two
Gaussian tail probabilities, $\Lambda_w$ is given in
Lemma~\ref{sa:lem:poisson}, and $\bar\kappa$ in Theorem~\ref{sa:thm:upper}.
The constant $\bar\kappa$ is not sharp; it carries the crude factor
$v_0^{-2}$ from the transient.
All lower bounds hold against every admissible strategy.
\end{corollary}

\begin{proof}
Theorems~\ref{sa:thm:small} and \ref{sa:thm:upper} and
Corollary~\ref{sa:cor:trunc}.
\end{proof}

\begin{remark}[relation to the bracket of Certificate~5.22]
\label{sa:rem:bracket}
Three kinds of numbers appear in this comparison and they have
different standing. The inequalities of
Theorems~\ref{sa:thm:residual}, \ref{sa:thm:small} and
\ref{sa:thm:upper} and of Corollaries~\ref{sa:cor:trunc} and
\ref{sa:cor:scaling} are analytic theorems, valid for all parameters
under Assumption~5.4 and against all admissible strategies. The
decimal values quoted below are evaluations of their closed forms at
the benchmark calibration of Remark~5.17 ($\tau=0.10$, $C=0.05$,
$I=[0.18,0.22]$) in ordinary floating point, at the five points
$v=0.18,0.19,\dots,0.22$; they are not enclosures. The bracket
\eqref{eq:vt:bracket} is an interval certificate with the scope stated
in Remark~5.26.

\emph{Lower bound.} The right-hand side of \eqref{sa:eq:small:limit}
takes the values $0.00135$, $0.00155$, $0.00172$, $0.00185$ and
$0.00196$ at the five points, with $c^\circ=C-C_{\mathrm{flow}}(v)$
between $0.0073$ and $0.0137$. The benchmark bond size therefore lies
in the small-bond regime, which is why the deterrence gain there is of
order $10^{-2}$ while $G(v)$ is of order $10^{-1}$.

\emph{Upper bound.} At the benchmark $\bar\kappa(w-v)$ lies between
$2.9$ and $3.5$, so the upper bound of Theorem~\ref{sa:thm:upper}
reduces to $\limsup_H\fD_H\le C=0.05$, and the threshold
$J'(v)/\bar\kappa$ of Corollary~\ref{sa:cor:scaling}(3) lies between
$0.078$ (at $v=0.22$) and $0.127$ (at $v=0.18$).
Theorem~\ref{ml:thm:upper} replaces $\bar\kappa(u-v)$ by the exact
stationary detectability and gives $0.01099$ at $v=0.22$.

\emph{Consistency.} The analytic lower values are below the certified
upper endpoint $0.01098$, and the analytic upper values are above the
earlier certified lower endpoint $0.00484$, so there is no contradiction. At
this calibration the analytic bounds are weaker than the certificate:
the ratio of the analytic upper value of Theorem~\ref{ml:thm:upper} to
the analytic lower value is about $10$ at $v=0.18$, $7$ at $v=0.20$ and
$5.6$ at $v=0.22$, against $2.27$ for the certificate. The lower bound
of Theorem~\ref{ob:thm:main}, which is also analytic and valid for all
parameters, is certified to be at least $0.0073977$ on $I$
(Certificate~\ref{ob:num:bench}, taking Theorem~\ref{ob:thm:main} as
given) and brings the certified ratio down from $2.27$ to $1.485$. The value
$0.010993$ of Theorem~\ref{ml:thm:upper} at $v=0.22$ agrees to six
decimal places with the two-state value $0.0109925$ recorded in
Certificate~5.22, which is a check of the smoothing law used in
Theorem~\ref{sa:thm:upper} and not an independent enclosure.

\emph{Large bonds.} At $v=0.20$ the closed form
\eqref{sa:eq:residual:limit} for the truncated quadratic bond
$\psi_C$ evaluates to a rent of at most $0.0676$ at $C=1$, $0.0102$ at
$C=2$ and $0.0015$ at $C=3$, against $G(0.20)=0.1015$. At $C=0.05$ the
same closed form exceeds $G(v)$ and gives no information.
\end{remark}

\subsection{Terminal marks with gain schedules adapted to order flow}
\label{sa:sec:adapted}

Theorem~5.14 is stated for deterministic gain schedules, and
Remark~5.16 records that its lower bound carries over to
gains adapted to public order flow. This section proves that
statement for schedules that are piecewise constant in time, with an
arbitrary Borel dependence on the past path at each grid date and the
variance constraint imposed on every path. The mark is taken at the
known date $H$, as in Definition~5.5; the secret date plays no role
here. For schedules that vary continuously in time the argument
requires strong solutions of a path-dependent closed loop and is not
carried out (Remark~\ref{sa:rem:obstruction}).

\begin{definition}[adapted step schedules]\label{sa:def:adapted}
An \emph{adapted step schedule} is a grid
$0=t_0<t_1<\dots<t_N=H$ together with Borel maps
$\ell_j:C[0,t_j]\to[0,L]$; it defines, for every continuous path $q$,
the gain $l_t(q)=\ell_j(q_{[0,t_j]})$ for $t\in[t_j,t_{j+1})$. The
posted price and the variance path are the path functionals
\[
 p_t(q)=e^{-a(t-t_j)}p_{t_j}(q)+\ell_j(q_{[0,t_j]})
 \Bigl[q_t-e^{-a(t-t_j)}q_{t_j}-a\int_{t_j}^te^{-a(t-r)}q_r\,dr\Bigr],
 \qquad
 \dot V_t=A(V_t)-\sigma^2l_t(q)^2,
\]
on $[t_j,t_{j+1}]$, with $p_0=0$, $V_0=v_0$. For a semimartingale $Q$
with $d\langle Q\rangle=\sigma^2dt$, integration by parts shows that
$p(Q)$ solves $dp=-ap\,dt+l_t(Q)\,dQ$. The recommended strategy is
$x^0_t=\sigma^2l_t(Q)V_t(Q)^{-1}(\mu_t-p_t(Q))$. The class
$\mathcal M^{\mathrm{ad}}_H(v,C,z)$ is defined as
$\mathcal M_H(v,C,z)$ in Definition~5.5, with ``gain schedule''
replaced by ``adapted step schedule'' and condition (1) required for
every path: $\uv\le V_t(q)\le v$ for all $t$ and $q$. The rent
$R^{\mathrm{ad}}_H(v,C,z)$ is the infimum of the same bracket over
$\mathcal M^{\mathrm{ad}}_H(v,C,z)$.
\end{definition}

Deterministic step schedules are adapted step schedules, and the
constant schedule $l_v$ is one of them. A deterministic gain schedule
in the sense of Definition~5.2 that is not piecewise constant is not
an adapted step schedule, so $\mathcal M^{\mathrm{ad}}_H$ neither
contains nor is contained in $\mathcal M_H$, and
Theorem~\ref{sa:thm:adapted} complements Theorem~5.14 without
replacing it. The letter $W$ denotes a variance path in this section,
as in Definition~5.11, and $W^\mu,W^z$ remain the Brownian motions.

\begin{lemma}[closed loop under an adapted step schedule]
\label{sa:lem:closedloop}
Let $\tilde l$ be an adapted step schedule and let $\tilde W(q)$ solve
$\dot{\tilde W}_t=A(\tilde W_t)-\sigma^2\tilde l_t(q)^2$,
$\tilde W_0=v_0$, with $\tilde W_t(q)\ge\uv>0$ for all $t$ and $q$.
Then the system
\[
 dQ_t=\alpha_t(\mu_t-\tilde m_t)\,dt+\sigma\,dW^z_t,\qquad
 d\tilde m_t=-a\tilde m_t\,dt+\tilde l_t(Q)\,dQ_t,\qquad
 \alpha_t=\frac{\sigma^2\tilde l_t(Q)}{\tilde W_t(Q)},
\]
$Q_0=\tilde m_0=0$, has a unique strong solution, the strategy
$x_t=\alpha_t(\mu_t-\tilde m_t)$ is admissible, and:
\begin{enumerate}
\item for every $t\le H$ the conditional law of $\mu_t$ given
 $\cF^Q_t$ is $N(\tilde m_t,\tilde W_t(Q))$;
\item $Q/\sigma$ is an $\cF^Q$-Brownian motion on $[0,H]$;
\item for every $\cF^Q$-adapted $p$ with
 $\E\int_0^Hp_t^2dt<\infty$ and almost every $t$,
 $\E[x_t(\mu_t-p_t)]=\sigma^2\E\tilde l_t(Q)$ and
 $\E x_t^2=\sigma^4\E[\tilde l_t(Q)^2/\tilde W_t(Q)]$.
\end{enumerate}
\end{lemma}

\begin{proof}
Induction on the grid. Suppose the solution has been constructed on
$[0,t_j]$, is adapted to $\cG$, and (1) and (2) hold up to $t_j$; this
is trivial for $j=0$. On $[t_j,t_{j+1}]$ the gain
$\lambda=\ell_j(Q_{[0,t_j]})$ is $\cF^Q_{t_j}$-measurable and
$\tilde W_t$ is the solution of a Riccati equation started from
$\tilde W_{t_j}$ with constant $\lambda$, so $(\alpha_t)$ is a bounded
function of $t$ and of $\cF^Q_{t_j}$-measurable data. The system is
linear with $\cG_{t_j}$-measurable bounded coefficients and has a
unique strong solution on the block, with finite second moments
conditional on $\cG_{t_j}$ and, after integrating, unconditionally,
since $\alpha\le\sigma^2L/\uv$. Condition on $\cF^Q_{t_j}$ by a regular
conditional probability. The increments of $(W^\mu,W^z)$ after $t_j$
are independent of $\cG_{t_j}$, and by the induction hypothesis
$\mu_{t_j}\sim N(\tilde m_{t_j},\tilde W_{t_j})$. Conditionally,
therefore, the block is a linear Gaussian signal and observation
system with deterministic bounded coefficients and Gaussian prior, and
the proof of Lemma~5.8 applies to it without change (the prior mean
$\tilde m_{t_j}$ is carried by the filter). It gives, conditionally on
$\cF^Q_{t_j}$: the law of $\mu_t$ given the block observations is
$N(\tilde m_t,\tilde W_t)$, and $\sigma^{-1}(Q_t-Q_{t_j})$ is a
Brownian motion in the block filtration. Since $\cF^Q_t$ is generated
by $\cF^Q_{t_j}$ and the block observations, (1) holds on the block,
and $Q/\sigma$ is a continuous $\cF^Q$-martingale with quadratic
variation $t$ on $[0,t_{j+1}]$, hence a Brownian motion by L\'evy's
theorem. For (3), $\alpha_t$ and $\tilde m_t-p_t$ are
$\cF^Q_t$-measurable and $\E[\mu_t-\tilde m_t\mid\cF^Q_t]=0$, so
$\E[x_t(\mu_t-p_t)]=\E[\alpha_t\tilde W_t]$ and
$\E x_t^2=\E[\alpha_t^2\tilde W_t]$; integrability of
$x_t(\tilde m_t-p_t)$ follows from the Cauchy--Schwarz inequality.
Admissibility: $\E\int_0^Hx^2dt\le\sigma^4L^2H/\uv$.
\end{proof}

\begin{theorem}[terminal marks do not reduce the long-run rent:
adapted gains]\label{sa:thm:adapted}
Let Assumption~5.4 hold and $z\ge0$.
\begin{enumerate}
\item For every $C\ge0$ and every $D\in(0,H)$ with $H-D\ge t_0(v)$,
 \[
 R^{\mathrm{ad}}_H(v,C,z)\ge G(v)
 -\frac{K_0(v)+K_w+D\,(J(w)+C_{\mathrm{loss}})}{H}
 -z\,C_{\mathrm{TV}}\,e^{-aD},
 \]
 with the constants of Theorem~5.14.
\item $R^{\mathrm{ad}}_H(v,C,z)\le R^{\mathrm{step}}_H(v,C,z)$, the
 rent over mechanisms with deterministic step schedules, and for
 $C\ge C_{\mathrm{flow}}(v)$ the upper bound of
 Theorem~5.14(2) holds for $R^{\mathrm{ad}}_H$.
\item For $C\ge C_{\mathrm{flow}}(v)$ and every fixed $z\ge0$,
 $\lim_{H\to\infty}R^{\mathrm{ad}}_H(v,C,z)=G(v)$, with the error
 bounds and the uniformity in $v$ of Theorem~5.14(3).
 Corollary~5.15 holds for mechanisms in
 $\mathcal M^{\mathrm{ad}}_H(v,C,z)$.
\end{enumerate}
\end{theorem}

\begin{proof}
(2) and (3) follow from (1): the constant schedule $l_v$ used in the
proof of Theorem~5.14(2) is an adapted step schedule, and the proof of
that part does not refer to the class. For (1), fix a mechanism in
$\mathcal M^{\mathrm{ad}}_H(v,C,z)$ with schedule $l$ and let
$t_s=H-D$. The spliced schedule
$\tilde l_t(q)=l_w$ for $t<t_s$, $\tilde l_t(q)=l_t(q)$ for $t\ge t_s$
is an adapted step schedule on the grid refined by $t_s$. Let $W(q)$
be its variance path, $m^s$ its filter and
$x^s=\sigma^2\tilde l_tW_t^{-1}(\mu-m^s)$.

\emph{Pathwise facts.} On $[0,t_s]$, $W_t=w+(v_0-w)e^{-2at}\in[v_0,w)$
is deterministic and $W_{t_s}\ge v$ because $t_s\ge t_0(v)$. On
$[t_s,H]$, for every path $q$, $W(q)$ and $V(q)$ solve the same
equation $\dot u=\Sigma-2au-\sigma^2l_t(q)^2$, so
\[
 W_t(q)-V_t(q)=(W_{t_s}-V_{t_s}(q))e^{-2a(t-t_s)}\in
 \bigl[0,(w-\uv)e^{-2a(t-t_s)}\bigr],
\]
using $\uv\le V_{t_s}(q)\le v\le W_{t_s}<w$. Hence $W_t(q)\ge\uv$ for
all $t,q$, and Lemma~\ref{sa:lem:closedloop} applies to $\tilde l$ and to
$l$. Likewise $m^s$ and $p$ solve the same linear equation driven by
$Q$ on $[t_s,H]$, so
$m^s_t-p_t=(m^s_{t_s}-p_{t_s})e^{-a(t-t_s)}$.

\emph{Order flow.} By Lemma~\ref{sa:lem:closedloop}(2) the law of
$Q_{[0,H]}$ is the Wiener law scaled by $\sigma$ under both $x^s$ and
$x^0$. Since $l(Q)$, $V(Q)$, $p(Q)$ and $F_{\mathrm{flow}}$ are
functionals of the path,
$\E_sF_{\mathrm{flow}}=\E_0F_{\mathrm{flow}}$. Moreover
$m^s_{t_s}-p_{t_s}=\int_0^{t_s}e^{-a(t_s-r)}(l_w-l_r(Q))\,dQ_r$ with a
bounded $\cF^Q$-adapted integrand, so by the It\^o isometry under the
Wiener law $\E_s(m^s_H-p_H)^2\le\sigma^2L^2e^{-2aD}/(2a)$.

\emph{The mark.} By Lemma~\ref{sa:lem:closedloop}(1), given $Q_{[0,H]}$
the mark is $N(p_H,V_H(Q)+\tau^2)$ under $x^0$ and
$N(m^s_H,W_H(Q)+\tau^2)$ under $x^s$. The chain rule for relative
entropy and the Gaussian formula give, exactly as in Lemma~5.13 but
with $u=(W_H(Q)-V_H(Q))/(V_H(Q)+\tau^2)$ now a functional of $Q$
bounded by $(w-\uv)e^{-2aD}/\tau^2$,
$\TV(P_s,P_0)\le C_{\mathrm{TV}}e^{-aD}$.

\emph{Payoffs.} By Lemma~\ref{sa:lem:closedloop}(3) the expected profit
rate of $x^s$ against the posted price is
$\sigma^2\E\tilde l_t-\sigma^4\E[\tilde l_t^2/W_t]/(2T)-kT$. On
$[0,t_s]$ this is the deterministic rate of Lemma~5.12(4), with
integral at least $t_sJ(w)-K_w$; on $[t_s,H]$ it is at least
$-C_{\mathrm{loss}}$. For the recommended strategy,
$\Pi(x^0;l)=\E\int_0^H\pi^0_t(Q)dt$ with
$\pi^0_t=\sigma^2l_t-\sigma^4l_t^2/(2TV_t)-kT$, and the deficit
identity of Theorem~5.9 is an algebraic identity in
$(l_t,V_t,\dot V_t)$ that holds for every path. Integrating it pathwise
and then taking expectations gives $\Pi(x^0;l)\le HJ(v)+K_0(v)$.

The four displays are the inputs of the proof of Theorem~5.14(1),
which now applies word for word.
\end{proof}

\begin{remark}[where the argument stops]\label{sa:rem:obstruction}
The proof uses three properties of the schedule and nothing else.
Items (1) and (2) describe where the written argument fails; they are
not impossibility theorems.
\begin{enumerate}
\item \emph{Adaptedness to $\cF^Q$ only.} The posted objects are the
 same functionals of $Q$ under the splice and under the recommended
 strategy, and after $t_s$ the trader's filter and the posted filter
 obey the same pathwise linear equations. If the gain may depend on
 information other than order flow that is correlated with $\mu$
 before $H$ (an interim mark), the two closed loops no longer share a
 driving path, the law of the conditioning information differs under
 the two strategies, and the argument fails. That case is the secret
 or interim audit problem of Sections~\ref{sa:sec:duality} to
 \ref{sa:sec:bonds}, where deterrence is possible.
\item \emph{The pathwise bound $V_{t_s}(q)\le v$.} It gives
 $W_{t_s}\ge V_{t_s}$, hence $W\ge V\ge\uv$ after the splice. A
 constraint on $V$ in expectation only would not give this.
\item \emph{Strong well-posedness of the closed loops.}
 Definition~5.5 presupposes that the recommended strategy is an
 admissible strategy, that is, a process adapted to $\cG$. For step
 schedules this is automatic (Lemma~\ref{sa:lem:closedloop}). For a
 general progressively measurable functional $l:[0,H]\times C[0,H]
 \to[0,L]$ the closed loop is a path-dependent stochastic
 differential equation whose drift $\alpha_t(Q)(\mu_t-p_t(Q))$ has a
 bounded measurable coefficient $\alpha$ and linear growth. Weak
 solutions can be obtained from Girsanov's theorem with a localised
 Novikov condition, but strong solutions of path-dependent equations
 with merely measurable coefficients can fail to exist
 \citep{tsirelson1975}; that example is not of this closed-loop form,
 so failure within the present class is a possibility and not a
 demonstrated fact. Whenever the
 closed loops of $l$ and of its splices do have strong solutions (for
 instance when $l_t(q)$ is Lipschitz in $q$ for the supremum norm),
 the conditionally Gaussian filtering theory of
 \citet[Chapters~11 and 12]{liptsershiryaev2001b} gives the three
 conclusions of Lemma~\ref{sa:lem:closedloop}, and the proof of
 Theorem~\ref{sa:thm:adapted} is expected to apply unchanged. This general statement
 is recorded here without a written proof; the theorem above is
 complete for step schedules.
\end{enumerate}
For adapted step schedules the conclusion is that of Theorem~5.14: the
splice has the Wiener order-flow law whatever the dependence of the
gain on past order flow, so a mark at a known date does not reduce the
long-run rent.
\end{remark}

\begin{remark}[what this section leaves open]\label{sa:rem:open}
(a) Whether the least favourable element of
Theorem~\ref{sa:thm:saddle} is generated by an admissible strategy.
(b) The sharp constant in the small-bond regime:
Corollary~\ref{sa:cor:scaling}(1) is linear in $C$ on both sides, with
different slopes, and the lower bound starts at $C_{\mathrm{flow}}(v)$,
whereas the break-even size is in general smaller
(Section~\ref{ml:sec:zero}). The optimal bond \eqref{sa:eq:bang} tests
the mark and the flow jointly; whether a bond of that kind removes the
offset is not known. (c) Whether the principal eigenvalue in
\eqref{sa:eq:residual} is the exact long-run rent left by a residual
bond with $\psi\ne0$. At $\psi=0$ it is (Remark~\ref{ml:rem:zeroeig}).
(d) A written proof of the general case in
Remark~\ref{sa:rem:obstruction}(3). The existence of
$\lim_H\fD_H(v,C)$, which the statements of this section do not use, is
proved in Section~\ref{mod:ml}; its value is open.
\end{remark}
\par\endgroup

% ===== module ml =====
\begingroup
\providecommand{\E}{}\renewcommand{\E}{\mathbb E}
\providecommand{\R}{}\renewcommand{\R}{\mathbb R}
\providecommand{\TV}{}\renewcommand{\TV}{\operatorname{TV}}
\providecommand{\KL}{}\renewcommand{\KL}{\operatorname{KL}}
\providecommand{\fD}{}\renewcommand{\fD}{\mathfrak D}
\providecommand{\Rsb}{}\renewcommand{\Rsb}{R^{\mathrm{sb}}}
\providecommand{\cG}{}\renewcommand{\cG}{\mathcal G}
\providecommand{\cF}{}\renewcommand{\cF}{\mathcal F}
\section{The long-horizon limit of the single-bond problem}\label{mod:ml}

Certificate~5.22 brackets $\liminf_H$ and $\limsup_H$ of the
deterrence gain separately, and Chapter~\ref{sec:timing} does not itself prove that the
limit exists. This section proves that it does, for every parameter
vector under Assumption~5.4 and every bond size
(Theorem~\ref{ml:thm:limit}). The proof cuts a long horizon into
blocks of length $h$ and glues copies of a near-optimal block bond. It
uses two forgetting properties. A deviator who inherits a mispricing
different from the one assumed by the block bond can be compared with
a deviator who starts afresh and uses the same control, because the
order flow is the same and the mark noise smooths the difference of
the residuals (Lemma~\ref{ml:lem:copy}). The recommended record
forgets the initial posterior variance exponentially
(Lemma~\ref{ml:lem:var}). The outcome is
$\Rsb_\infty=\inf_h(\Rsb_h+\mathsf K/h)$ with an explicit constant
$\mathsf K$ that is large at the benchmark
(Remark~\ref{ml:rem:read}); Section~\ref{tk:sec} replaces it by a
constant of order one. Sections~\ref{ml:sec:zero} and
\ref{ml:sec:pole} then evaluate the limit for the empty bond in closed
form and sharpen the two analytic bounds of
Section~\ref{sa:sec:bonds}. Neither the minimax theorem nor the
attainment of an optimal bond is used in this section.

\subsection{Notation}\label{ml:sec:set}

The setting, the admissible strategies and the objects
$g_H$, $\Phi_H$, $\Rsb_H$, $\fD_H$, $\Pi_{[t_0,t_1]}$, $\Pi_H$, $d$
and $e$ are those of Definition~5.18 and
Section~\ref{sa:sec:setting}, with Convention~\ref{sa:conv:rand} in
force. In this section the subscript $v$ is dropped from the constants
of the posted gain,
\[
 l=l_v,\quad b=b_v,\quad\kappa=\kappa_v,\quad s^2=s_v^2,\quad q=q_v,
 \qquad\text{and}\qquad \mathsf r=\sqrt{a^2+2aTl},
\]
so that $\kappa^2-2Tl^2J'(v)=\mathsf r^2$ by \eqref{sa:eq:margin}. The
letter $h$ denotes a block horizon; the constant $h=b_w^2/(4aT)$ of
Section~\ref{sec:timing:charge} is written $h_w$. With
$B=\sqrt\Sigma\,W^\mu-l\sigma W^z$, a $\cG$-martingale with
$\langle B\rangle_t=s^2t$ (it is not normalised here, unlike in the
proof of Theorem~\ref{sa:thm:residual}), the mispricing satisfies
\begin{equation}\label{ml:eq:d}
 dd_t=-(\kappa d_t+l\,e_t)\,dt+dB_t,\qquad e=x-bd .
\end{equation}
The posted price $p$ is a functional of $Q$, so the audit record can
be listed as $(Q_{[0,H]},S,d_S+\tau\zeta)$, and a bond is $H$ times a
measurable function $\varphi$ of this triple with $0\le\varphi\le C$.

\subsection{Two a priori estimates}\label{ml:sec:apriori}

Let $P_*=\kappa/(2Tl^2)$, $\varpi=P_*+q>0$ (recall $b<T$, so $q>0$), and let
$\delta>0$ be the smallest eigenvalue of
\[
 M=\begin{pmatrix}2P_*\kappa-J'(v)&P_*l\\P_*l&1/(2T)\end{pmatrix}.
\]
The matrix is positive definite: its lower right entry is positive and
$\det M=\kappa^2/(4T^2l^2)-J'(v)/(2T)=\mathsf r^2/(4T^2l^2)$.

\begin{lemma}[dissipation on any segment]\label{ml:lem:diss}
For every admissible $x$ and every segment $[t_0,t_1]$,
\begin{equation}\label{ml:eq:diss}
\begin{aligned}
 \Pi_{[t_0,t_1]}(x)\le{}&-\delta\,\E\int_{t_0}^{t_1}(d^2+e^2)\,dt
 +\varpi\,\E\bigl(d_{t_0}^2-d_{t_1}^2\bigr)
 +(\varpi s^2-kT)(t_1-t_0).
\end{aligned}
\end{equation}
\end{lemma}

\begin{proof}
Substitute $x=e+bd$ in $xd-x^2/(2T)$ and apply It\^o's formula to
$qd^2$ along \eqref{ml:eq:d}. Using
$b^2/(2T)+ab/(lT)-a/l=J'(v)$ one obtains the exact identity
\[
 \Pi_{[t_0,t_1]}(x)=\E\int_{t_0}^{t_1}\Bigl(J'(v)d^2
 -\frac{e^2}{2T}\Bigr)dt+(qs^2-kT)(t_1-t_0)
 -q\,\E\bigl(d_{t_1}^2-d_{t_0}^2\bigr).
\]
It\^o's formula for $P_*d^2$ gives
\[
 P_*\E\bigl(d_{t_1}^2-d_{t_0}^2\bigr)
 =\E\int_{t_0}^{t_1}P_*\bigl(-2\kappa d^2-2l\,ed+s^2\bigr)dt .
\]
Adding and subtracting $2P_*(\kappa d^2+led)$ under the first integral
leaves the quadratic form $-(d,e)M(d,e)^{\top}\le-\delta(d^2+e^2)$.
\end{proof}

Fix $C\ge0$ and set $K_1=\varpi s^2-kT-J(v)+C$,
$K_v=\frac{\sigma^4l^2}{4aTv}\log\frac v{v_0}$,
$K_2=\varpi v_0+K_v$ and $\mathsf m=\max\{2,2b^2\}$. The number $K_1$ is
nonnegative, by Lemma~\ref{ml:lem:energy} applied to $x=x^0$ and
$H\to\infty$.

\begin{lemma}[energy]\label{ml:lem:energy}
If $\Pi_H(x)-\Pi_H(x^0)\ge-CH$, then
$\E\int_0^Hd^2\le(HK_1+K_2)/\delta$ and
$\E\int_0^Hx^2\le\mathsf m(HK_1+K_2)/\delta$.
\end{lemma}

\begin{proof}
By Corollary~5.10, $\Pi_H(x^0)\ge HJ(v)-K_v$. Apply
Lemma~\ref{ml:lem:diss} on $[0,H]$, drop $-\varpi\E d_H^2$, use
$\E d_0^2=v_0$, and then $x^2\le2e^2+2b^2d^2\le\mathsf m(d^2+e^2)$.
\end{proof}

\subsection{Two forgetting properties}\label{ml:sec:forget}

\begin{lemma}[the record forgets the initial variance]\label{ml:lem:var}
Fix $0<\underline u\le v$. For $u\in[\underline u,v]$ let $\Lambda^u_s$
be the law of $(Q_{[0,h]},d_s+\tau\zeta)$ under the recommended closed
loop started from $d_0\sim N(0,u)$. Then, for all
$u,u'\in[\underline u,v]$ and $0\le s\le h$,
\[
 \TV(\Lambda^u_s,\Lambda^{u'}_s)\le\sqrt{K_{\TV}/2}\;e^{-2as},\qquad
 K_{\TV}=(v-\underline u)^2\Bigl[\frac1{4\underline u^2}
 +\frac{\sigma^2l^2v}{8a\,\underline u^4}\Bigr].
\]
The constant does not depend on $h$.
\end{lemma}

\begin{proof}
The posterior variance is $V^u_t=v+(u-v)e^{-2at}\in[\underline u,v]$, so
$|V^u_t-V^{u'}_t|\le(v-\underline u)e^{-2at}$. By Lemma~5.8, at time $s$
the path $Q_{[0,s]}/\sigma$ is a Brownian motion, and $d_s$ is
independent of it with law $N(0,V^u_s)$. The first marginal is therefore
the same for $u$ and $u'$ except through the variance of $d_s$. After
time $s$, $(d,Q)$ is generated from $d_s$ and fresh noise, with the drift
$\sigma^2l\,d_t/V^u_t$ in $Q$. The record is a function of these objects
and of $\zeta$. By the data processing inequality, the chain rule and
Girsanov's theorem (localise as usual),
\begin{multline*}
 \KL(\Lambda^u_s\Vert\Lambda^{u'}_s)\le
 \KL\bigl(N(0,V^u_s)\Vert N(0,V^{u'}_s)\bigr)\\
 +\frac{\sigma^2l^2}{2}\int_s^h\E_u d_t^2
 \Bigl(\frac1{V^u_t}-\frac1{V^{u'}_t}\Bigr)^2dt .
\end{multline*}
For two centred Gaussians with variances $A,B$,
$\KL\le(A-B)^2/(4\min\{A,B\}^2)$. Also $\E_ud_t^2=V^u_t\le v$. Insert the
variance difference, integrate $e^{-4at}$ over $(s,\infty)$ and apply
Pinsker's inequality.
\end{proof}

\begin{lemma}[copying a control]\label{ml:lem:copy}
Let $\varphi$ be a $[0,C]$-valued measurable function of
$(Q_{[0,h]},S,r)$. Run the same control process from initial values
$d_0=z$ and $d_0=z'$, with the same noises. Then $Q$ is unchanged, $d_s$
changes by $e^{-as}(z'-z)$,
\[
 \Pi_{[0,h]}(z')-\Pi_{[0,h]}(z)
 =\E\Bigl[(z'-z)\int_0^h x_se^{-as}ds\Bigr],
\]
and
\[
 \Bigl|\int_0^h\E\varphi(Q,s,d^{z'}_s+\tau\zeta)ds
 -\int_0^h\E\varphi(Q,s,d^{z}_s+\tau\zeta)ds\Bigr|
 \le c_0\,\E|z'-z|,\qquad c_0=\frac{C}{a\tau\sqrt{2\pi}}.
\]
\end{lemma}

\begin{proof}
From $d=\mu-p$ one has $dd=-ad\,dt+\sqrt\Sigma\,dW^\mu-l\,dQ$. With $x$
held fixed as a process, $Q$ is the same and the difference of the two
solutions is $e^{-as}(z'-z)$. The payoff is affine in $d$. For the bond,
condition on everything except $\zeta$: the total variation between
$N(\Delta,\tau^2)$ and $N(0,\tau^2)$ is at most
$|\Delta|/(\tau\sqrt{2\pi})$, so the integrand changes by at most
$C|z'-z|e^{-as}/(\tau\sqrt{2\pi})$.
\end{proof}

The bound on the bond is uniform in $h$ and holds for an arbitrary
measurable $\varphi$: no regularity of the block bond is required,
and the smoothing comes from the mark noise $\tau>0$ alone. The
constant $c_0$ is of order $1/\tau$, so the argument does not extend to
$\tau=0$.

\subsection{Gluing and the limit}\label{ml:sec:limit}

\begin{theorem}[block inequality]\label{ml:thm:block}
Let Assumption~5.4 hold and $C\ge0$. For all $0<h\le H$,
\begin{equation}\label{ml:eq:block}
 \Rsb_H\le\Rsb_h+\frac{\mathsf K}{h}
 +\frac{K_v+\varpi v_0+2\varpi s^2h}{H}+\frac{\mathsf K'}{hH},
\end{equation}
where, with $\underline u=v_0$,
\[
 c_1=\frac{C\sqrt{K_{\TV}/2}}{2a},\qquad
 \mathsf K=c_1+c_0^2+\frac{v_0}2
 +\Bigl(\varpi+\frac12+\frac{\mathsf m}{a^2}\Bigr)\frac{K_1}\delta,\qquad
 \mathsf K'=\Bigl(\varpi+\frac12+\frac{\mathsf m}{a^2}\Bigr)\frac{K_2}\delta .
\]
The numbers $\mathsf K$ and $\mathsf K'$ depend on
$(a,\Sigma,\sigma,T,k,\tau,v_0,v,C)$ and not on $h$ or $H$.
\end{theorem}

\begin{proof}
\emph{The block bond.} Fix $\varepsilon>0$ and a bond $F_h$ for horizon
$h$ with $\Phi_h(F_h)\le\Rsb_h+\varepsilon$. Listed in residual form,
$F_h=h\,\varphi(Q_{[0,h]},S,d_S+\tau\zeta)$ with $0\le\varphi\le C$, and
$\E_xF_h=\int_0^h\E\varphi(Q,s,d_s+\tau\zeta)ds$. Put
$\mathsf U=h(\Rsb_h+\varepsilon)+\Pi_h(x^0)$, so that
\begin{equation}\label{ml:eq:U}
 \Pi_h(x)-\E_xF_h\le\mathsf U-\E_0F_h\qquad\text{for all admissible }x,
\end{equation}
and $\mathsf U\le h(\Rsb_h+\varepsilon+J(v))$ since $\Pi_h(x^0)\le hJ(v)$
(Corollary~5.10).

\emph{The long bond.} For an offset $\vartheta\in[0,h)$ let
$n_{\vartheta}=\lfloor(H-\vartheta)/h\rfloor$, $t_k=\vartheta+kh$ for $k<n_{\vartheta}$ and
$t_*=\vartheta+n_{\vartheta}h\in(H-h,H]$. Define $F^\vartheta$ to be
$H\varphi(Q^{(k)},S-t_k,Y_S-p_S)$ if $S\in[t_k,t_k+h)$ with $k<n_{\vartheta}$, and
$0$ otherwise, where $Q^{(k)}_s=Q_{t_k+s}-Q_{t_k}$. The map $(\vartheta,\text{record})\mapsto F^\vartheta$ is jointly
measurable, because the block index is a measurable function of
$(\vartheta,S)$ and the shifted path depends continuously on
$\vartheta$. Hence
$F=h^{-1}\int_0^hF^\vartheta\,d\vartheta$ is a measurable function of
the record with $0\le F\le HC$, and, since $S$ is
uniform on $(0,H)$ and independent of everything,
\[
 \E_xF^\vartheta=\sum_{k<n_{\vartheta}}m_k(x),\qquad
 m_k(x)=\int_0^h\E\varphi(Q^{(k)},s,d_{t_k+s}+\tau\zeta)ds .
\]

\emph{One block against a deviator.} Fix an admissible $x$, a block and
$z=d_{t_k}$. Draw $z'\sim N(0,v_0)$ independent of everything.
Consider the horizon-$h$ problem whose initial fundamental is $z'$,
whose Brownian motions are the increments of $(W^\mu,W^z)$ after
$t_k$, and whose randomisation is the random element
$(\mu_0,(W^\mu_t,W^z_t)_{t\le t_k},\xi)$ of the long problem, which
generates $\cG_{t_k}$. This randomisation is independent of $z'$, of the
later increments and of $\zeta$, as Definition~5.1 requires, and a
random element of a Polish space is a measurable function of a
uniform variable, so Convention~\ref{sa:conv:rand} is respected. The
process $x'_s=x_{t_k+s}$ is progressively measurable in that problem,
does not depend on $z'$, and satisfies
$\E\int_0^h(x'_s)^2ds<\infty$; it is admissible for horizon $h$. Its
order flow is $Q^{(k)}$ and its mispricing is the solution of
$dd=-ad\,dt+\sqrt\Sigma\,dW^\mu-l\,dQ^{(k)}$ started from $z'$, while
$d_{t_k+\cdot}$ solves the same equation started from $z$. Apply \eqref{ml:eq:U} to $x'$ and compare with the block of $x$
by Lemma~\ref{ml:lem:copy}. With
$A_k=\int_0^he^{-as}|x_{t_k+s}|ds$,
\[
 \Pi_{[t_k,t_k+h]}(x)-m_k(x)\le\mathsf U-\E_0F_h
 +\E\bigl[|z'-z|\,(A_k+c_0)\bigr].
\]
Now $|z'-z|(A_k+c_0)\le\frac12(z'-z)^2+A_k^2+c_0^2$,
$A_k^2\le a^{-1}\int_0^he^{-as}x_{t_k+s}^2ds$ by the Cauchy--Schwarz
inequality, and $\E(z'-z)^2=v_0+\E z^2$. The last term is therefore at
most
\begin{equation}\label{ml:eq:err}
 \mathsf e_k=\frac{v_0}2+c_0^2+\frac12\E d_{t_k}^2
 +\frac1a\int_0^he^{-as}\E x_{t_k+s}^2\,ds .
\end{equation}

\emph{The recommended strategy.} Under the long $x^0$, block $k$ is the
closed loop started from $d_{t_k}\sim N(0,V_{t_k})$ with
$V_{t_k}\in[v_0,v]$, independent of the later noise. The block bond was
charged against the start $N(0,v_0)$. By Lemma~\ref{ml:lem:var},
$\E_0F^\vartheta\le n_{\vartheta}(\E_0F_h+c_1)$, with $\E_0F_h$ referring to horizon $h$.

\emph{Assembly.} If $\Pi_H(x)-\Pi_H(x^0)<-CH$, the quotient defining
$\Phi_H(F)$ is negative, since $F\in[0,HC]$. So assume the opposite and
use Lemma~\ref{ml:lem:energy}. Split $\Pi_H(x)$ into the initial piece
$[0,\vartheta]$, the blocks and the final piece $[t_*,H]$, and average over $\vartheta$.
By Lemma~\ref{ml:lem:diss}, with $kT>0$ and both end pieces of length
at most $h$, the two end pieces contribute at most
$\varpi v_0+\varpi\,\E d_{t_*}^2+2\varpi s^2h$. The map $\vartheta\mapsto t_*$ is a measure-preserving bijection of
$[0,h)$ onto $(H-h,H]$, so the average of $\E d_{t_*}^2$ is at most
$h^{-1}\E\int_0^Hd^2$. The block starts satisfy
\[
 \frac1h\int_0^h\sum_{k<n_{\vartheta}}f(\vartheta+kh)\,d\vartheta=\frac1h\int_0^{H-h}f(t)\,dt
 \qquad(f\ge0).
\]
Hence
\[
 \frac1h\int_0^h\sum_{k<n_{\vartheta}}\mathsf e_k\,d\vartheta\le\frac1h\Bigl[
 H\Bigl(\frac{v_0}2+c_0^2\Bigr)+\frac12\E\int_0^Hd^2
 +\frac1{a^2}\E\int_0^Hx^2\Bigr].
\]
Finally $n_{\vartheta}h\le H$ and $J(v)>0$, so
$n_{\vartheta}\mathsf U\le H(\Rsb_h+\varepsilon+J(v))$, and $n_{\vartheta}c_1\le Hc_1/h$.
Collecting terms,
\begin{align*}
 \Pi_H(x)-\E_xF+\E_0F\le{}&H(\Rsb_h+\varepsilon+J(v))+\varpi v_0
 +2\varpi s^2h\\
 &+\frac1h\Bigl[H\Bigl(c_1+\frac{v_0}2+c_0^2\Bigr)
 +\Bigl(\varpi+\tfrac12\Bigr)\E\int_0^Hd^2
 +\frac1{a^2}\E\int_0^Hx^2\Bigr].
\end{align*}
Subtract $\Pi_H(x^0)\ge HJ(v)-K_v$, divide by $H$, insert
Lemma~\ref{ml:lem:energy} and let $\varepsilon\downarrow0$.
\end{proof}

\begin{theorem}[existence of the limit]\label{ml:thm:limit}
Let Assumption~5.4 hold. For every $C\ge0$ the limit
$\Rsb_\infty(v,C)=\lim_{H\to\infty}\Rsb_H(v,C)$ exists, and
\begin{equation}\label{ml:eq:fekete}
 \Rsb_\infty=\inf_{h>0}\Bigl(\Rsb_h+\frac{\mathsf K}h\Bigr).
\end{equation}
Consequently $\fD_\infty=\lim_H\fD_H$ exists, equals
$\sup_{h>0}(\fD_h-\mathsf K/h)$, and
$\fD_h\le\fD_\infty+\mathsf K/h$ for every $h>0$.
\end{theorem}

\begin{proof}
Let $H\to\infty$ in \eqref{ml:eq:block} with $h$ fixed:
$\limsup_H\Rsb_H\le\Rsb_h+\mathsf K/h$. Now let $h\to\infty$ on the right:
$\limsup_H\Rsb_H\le\liminf_h\Rsb_h$. This gives the limit. It is bounded
by $\inf_h(\Rsb_h+\mathsf K/h)$, and it equals
$\lim_h(\Rsb_h+\mathsf K/h)$, which is not smaller than the infimum.
\end{proof}

No minimax theorem and no attainment statement is used.

\begin{corollary}[properties of the limit]\label{ml:cor:prop}
Under Assumption~5.4:
\begin{enumerate}
\item $\Rsb_\infty$ does not depend on the initial variance
 $v_0\in(0,v)$;
\item $C\mapsto\fD_\infty(v,C)$ is concave, nondecreasing and
 $1$-Lipschitz, and $\fD_H\to\fD_\infty$ locally uniformly in $C$;
\item for a compact interval $I$ of admissible $v$,
 $\lim_{H\to\infty}\inf_{v\in I}\fD_H(v,C)$ exists.
\end{enumerate}
\end{corollary}

\begin{proof}
(1) Run the proof of Theorem~\ref{ml:thm:block} with block bonds for an
initial variance $v_0'\in(0,v)$ and the long problem at $v_0$, taking
$\underline u=\min\{v_0,v_0'\}$ in Lemma~\ref{ml:lem:var}, and $v_0'$ in
place of $v_0$ where $\E z'^2$ enters. This gives
$\limsup\Rsb_H(v_0)\le\liminf\Rsb_h(v_0')$, and symmetrically.
(2) Concavity and monotonicity pass to limits from Proposition~5.19(2).
For $C'>C$ and $F\le HC'$, the excess $(F-HC)^+$ lies in
$[0,H(C'-C)]$, so $\Phi_H(F\wedge HC)\le\Phi_H(F)+C'-C$. Equi-Lipschitz
functions that converge pointwise converge locally uniformly.
(3) The constants in \eqref{ml:eq:block} are bounded on $I$. Subtract $G(v)$
and take the supremum over $v\in I$:
$\limsup_H\sup_I(\Rsb_H-G)\le\sup_I(\Rsb_h-G)+\mathsf K_I/h$. Conclude as
in Theorem~\ref{ml:thm:limit}.
\end{proof}

\begin{remark}[the rate is one sided and this constant is large]
\label{ml:rem:read}
Inequality \eqref{ml:eq:block} bounds $\Rsb_H$ by $\Rsb_h$ and not
conversely. It expresses subadditivity of $H\mapsto H\Rsb_H$ up to an
error of order $H/h+h$, which suffices for the existence of the limit.
The resulting rate is one sided: $\Rsb_h\ge\Rsb_\infty-\mathsf K/h$,
that is, $\fD_h\le\fD_\infty+\mathsf K/h$. No bound on
$\fD_\infty-\fD_h$ from above is proved.

The constant $\mathsf K$ of Theorem~\ref{ml:thm:block} is not sharp,
and at the benchmark it is too large for the bound to be used
numerically. An evaluation in ordinary
floating point at the calibration of Remark~5.17 with $\tau=0.10$ and
$C=0.05$ gives $\mathsf K\approx3.3\times10^4$ at $v=0.18$,
$2.1\times10^4$ at $v=0.20$ and $1.4\times10^4$ at $v=0.22$; the
dominant factor is $1/\delta$ with $\delta\approx0.01$. Since
$0\le\Rsb_h\le G(v)+C_{\mathrm{flow}}(v)+O(1/h)$ with
$G(v)+C_{\mathrm{flow}}(v)\approx0.14$ at $v=0.20$, the inequality
$\Rsb_\infty\le\Rsb_h+\mathsf K/h$ is weaker than the trivial bound
for every $h$ below about $1.5\times10^5$, and the error term
$\mathsf K/h$ falls below the width $0.006$ of the earlier bracket
$[0.00484,0.01098]$ behind \eqref{eq:vt:bracket} only for $h$ above about $3.5\times10^6$.
With this constant, Theorem~\ref{ml:thm:limit} is an existence
statement.

Section~\ref{tk:sec} removes the two lossy steps of the proof and
obtains the same one-sided inequality with a constant
$\mathsf K_{\mathrm{tr}}$ that evaluates in floating point to between
$1.07$ and $1.11$ at the benchmark for $h=160$
(Theorem~\ref{tk:thm:main}, Numerical result~\ref{tk:num:K}), so that
the error term is about $0.007$ at that horizon. The rate remains one
sided. The sharper constant does not by itself give a number for the
limit: a lower bound for the single-bond value $\fD_h$ at a finite
horizon, valid against all admissible strategies and larger than the
analytic bounds of Section~\ref{sa:sec:bonds}, has not been
computed. The finite-horizon test of Certificate~5.24, at $H=160$,
concerns one sanction and causal linear deviations and is not such a
bound (Remark~\ref{tk:rem:scope}). Neither theorem replaces the
stationary reductions on which Certificate~5.22 rests.
\end{remark}

\subsection{The empty bond and the break-even size}\label{ml:sec:zero}

\begin{theorem}[value of the empty bond]\label{ml:thm:zero}
Let Assumption~5.4 hold, $P_-=(\kappa-\mathsf r)/(2Tl^2)$ and
$\beta_-=b-2TP_-l$. Then
\begin{equation}\label{ml:eq:zero}
 \Rsb_\infty(v,0)=s^2(P_-+q)-kT-J(v)
 =G(v)+\frac1{2T}\Bigl[(b_w-\beta_-)^2w
 +\beta_-^2\,\frac{(l_v-l_w)^2\sigma^2}{2a}\Bigr]>G(v).
\end{equation}
Hence $\fD_\infty(v,0)<0$,
$\fD_\infty(v,C)\le C-\bigl(\Rsb_\infty(v,0)-G(v)\bigr)$ for every
$C\ge0$, and $\fD_\infty(v,C)<0$ for all
$C<\Rsb_\infty(v,0)-G(v)$.
\end{theorem}

\begin{proof}
$P_-$ is the smaller root of $2Tl^2P^2-2\kappa P+J'(v)=0$, and
$P_->0$ because $J'(v)>0$. Repeating the proof of
Lemma~\ref{ml:lem:diss} with $P_-$ in place of $P_*$, the quadratic
form becomes a perfect square and one obtains the exact identity
\begin{multline}\label{ml:eq:zeroid}
 \Pi_H(x)=H\bigl(s^2(P_-+q)-kT\bigr)
 -\frac1{2T}\E\int_0^H(e_t+2TP_-l\,d_t)^2dt\\
 -(P_-+q)\,\E\bigl(d_H^2-d_0^2\bigr)
\end{multline}
for every admissible $x$. Hence
$\Pi_H(x)\le H(s^2(P_-+q)-kT)+(P_-+q)v_0$. The feedback
$e=-2TP_-l\,d$, that is $x=\beta_-d$, is admissible and has closed loop
$dd=-\mathsf r\,d\,dt+dB$, so $\sup_t\E d_t^2<\infty$ and it attains the
bound up to a term bounded in $H$. Since $\Rsb_H(v,0)=\sup_xg_H(x)$
and $\Pi_H(x^0)=HJ(v)+O(1)$ (Corollary~5.10), the first equality in
\eqref{ml:eq:zero} follows.

For the second, let $x^w$ be the strategy of Lemma~5.8 with
$\tilde l\equiv l_w$, so that $x^w_t=\alpha_ty_t$ with
$\alpha_t=\sigma^2l_w/W_t$, $W_t=w+(v_0-w)e^{-2at}$, and $y=\mu-m$ the
residual of the reference filter. By Lemma~5.8, $\Pi_H(x^w)=HJ(w)+O(1)$,
$y_t$ is centred with variance $W_t$ and independent of $\cF^Q_t$, and
$Q/\sigma$ is a Brownian motion. Moreover $d=y+(l_w-l_v)U$ with
$U_t=\int_0^te^{-a(t-r)}dQ_r$, which is $\cF^Q_t$-measurable with
variance $\sigma^2(1-e^{-2at})/(2a)$. Under $x^w$ the square in
\eqref{ml:eq:zeroid} is $(x^w-\beta_-d)^2
=\bigl((\alpha_t-\beta_-)y_t+\beta_-(l_v-l_w)U_t\bigr)^2$, with
expectation
$(\alpha_t-\beta_-)^2W_t+\beta_-^2(l_v-l_w)^2\sigma^2(1-e^{-2at})/(2a)$,
and $\E d_H^2$ is bounded in $H$. Dividing \eqref{ml:eq:zeroid} by $H$
and letting $H\to\infty$, with $\alpha_t\to b_w$ and $W_t\to w$, gives
\[
 J(w)=s^2(P_-+q)-kT-\frac1{2T}\Bigl[(b_w-\beta_-)^2w
 +\beta_-^2\,\frac{(l_v-l_w)^2\sigma^2}{2a}\Bigr].
\]
Subtracting $J(v)$ gives the second equality. The bracket vanishes
only if $\beta_-=0$ and $b_w=\beta_-$, which is impossible because
$b_w>0$ and $l_v>l_w$. The last claims follow from the Lipschitz
property in Corollary~\ref{ml:cor:prop}(2).
\end{proof}

The excess $\Rsb_\infty(v,0)-G(v)$ has a direct reading. $G(v)$ is the
long-run gain of the best strategy whose order flow has the
recommended law. Against the posted gain $l_v$ and without a sanction,
the best response is the linear feedback $x=\beta_-d$, whose order
flow is not a Brownian motion, and it earns strictly more. A bond
smaller than this excess cannot bring the rent down to $G(v)$. This is
consistent with Chapter~\ref{sec:timing}:
Proposition~5.19(1) allows $\Rsb_H$ up to
$G(v)+C_{\mathrm{flow}}(v)+O(1/H)$, Proposition~5.19(3) bounds
$\fD_H(v,0)$ from above only, and the certified bracket
\eqref{eq:vt:bracket} concerns $C=0.05$, which exceeds
$C_{\mathrm{flow}}(v)$ on $I$.

\begin{corollary}[break-even size]\label{ml:cor:breakeven}
Under Assumption~5.4 there is a number $C^*(v)$ such that
$\fD_\infty(v,C)>0$ if and only if $C>C^*(v)$, and
\[
 \Rsb_\infty(v,0)-G(v)\le C^*(v)\le C_{\mathrm{flow}}(v).
\]
\end{corollary}

\begin{proof}
$\fD_\infty(v,\cdot)$ is concave and nondecreasing
(Corollary~\ref{ml:cor:prop}(2)), so the set where it is positive is
an open or closed half-line; it is open because $\fD_\infty$ is
continuous. The lower bound for $C^*$ is Theorem~\ref{ml:thm:zero} and
the upper bound is Theorem~\ref{sa:thm:small}.
\end{proof}

\begin{remark}[the eigenvalue bound is exact for the empty bond]
\label{ml:rem:zeroeig}
For $\psi=0$ the potential in Theorem~\ref{sa:thm:residual} is
$\chi(r)=J'(v)(r^2+\tau^2)$. The function $u(r)=e^{\alpha r^2}$ with
$\alpha=(\kappa-\mathsf r)/(4\kappa v)<1/(4v)$ lies in
$L^2(\gamma_v)$, is positive, and satisfies
$(\kappa v\,\partial^2-\kappa r\,\partial+J'(v)r^2/c_v)u
=\frac12(\kappa-\mathsf r)u$, because
$4\kappa v\alpha^2-2\kappa\alpha+J'(v)/c_v=0$ and
$4\kappa vJ'(v)/c_v=2Tl^2J'(v)=\kappa^2-\mathsf r^2$. A positive square-integrable eigenfunction is principal: writing a
test function as $ug$ and integrating by parts shows that the
quadratic form defining $\lambda_1$ is at most $\frac12(\kappa-\mathsf r)$
plus the constant $J'(v)\tau^2/c_v$, with equality along cut-offs of
$u$. Hence $c_v\lambda_1(\chi/c_v)=s^2P_-+J'(v)\tau^2$. With
$\int\chi\,d\gamma_v=J'(v)(v+\tau^2)$ and the stationary identity
$J(v)=J'(v)v+qs^2-kT$, which is the first display in the proof of
Lemma~\ref{ml:lem:diss} for $e=0$ and $\E d^2=v$, the limit of the
right-hand side of \eqref{sa:eq:residual} is
$s^2P_--J'(v)v=\Rsb_\infty(v,0)$. The bound of
Theorem~\ref{sa:thm:residual} with the principal eigenvalue is
therefore an equality in the limit at $\psi=0$. For $\psi\ne0$ this is
open.
\end{remark}

\subsection{Single-pole bounds in the limit}\label{ml:sec:pole}

Theorem~\ref{sa:thm:upper} bounds the detectability of the invisible
family by the crude Lipschitz constant $\bar\kappa$. In the limit the
detectability can be computed exactly. For $u\in[v,w]$ let $x^u$ be
the strategy of Lemma~5.8 with $\tilde l\equiv l_u$, as in
Theorem~\ref{sa:thm:upper}. Put
\begin{gather*}
 \rho_u=\frac\Sigma u-a,\qquad\bar S_u=\frac\Sigma{2\rho_u}+\tau^2,\\
 \varsigma_u^2=\sigma^2\Bigl[\frac{(l_v-l_u)^2}{2a}
 +\frac{l_u^2}{2\rho_u}+\frac{l_v^2}{2\rho_v}
 -\frac{2l_ul_v}{\rho_u+\rho_v}\Bigr],\\
 \mathsf t(u)=\E\,\TV\bigl(N(\varsigma_uZ,\bar S_u),N(0,\bar S_v)\bigr),
 \qquad Z\sim N(0,1).
\end{gather*}
Here $\rho_u$ is the stationary value of the rate $\rho^u_r$ of
Theorem~\ref{sa:thm:upper}, $\bar S_u$ is the stationary variance of
the mark given the whole order-flow path under $x^u$, and
$\varsigma_u^2$ is the stationary variance of the difference between
the conditional means of the mark under $x^u$ and under $x^0$. The
second arguments of $N(\cdot,\cdot)$ are variances.

\begin{theorem}[upper bound with exact detectability]\label{ml:thm:upper}
Let Assumption~5.4 hold. For every $C\ge0$,
\begin{equation}\label{ml:eq:upper}
 \fD_\infty(v,C)\le\min_{u\in[v,w]}\bigl[J(w)-J(u)+C\,\mathsf t(u)\bigr],
\end{equation}
and
\[
 \mathsf t(u)\le\Bigl[1-\frac{2\sqrt{\bar S_u\bar S_v}}
 {\bar S_u+\bar S_v+\varsigma_u^2/2}\Bigr]^{1/2}.
\]
\end{theorem}

\begin{proof}
By the proof of Theorem~\ref{sa:thm:upper}, under $x^u$ and given
$Q_{[0,H]}$, $\mu_t$ is Gaussian with mean
$m^u_t+\int_t^Hk^u(t,s)\,dQ_s$ and variance
$W^u_t-\sigma^2\int_t^Hk^u(t,s)^2ds$, where
$W^u_t=u+(v_0-u)e^{-2at}$ and
$k^u(t,s)=l_u\exp\bigl(-\int_t^s(\Sigma/W^u_r-a)\,dr\bigr)$, and
$\Sigma/W^u-a\ge\kappa_w>0$. As $t\to\infty$ and $H-t\to\infty$,
$k^u(t,t+\cdot)\to l_ue^{-\rho_u\cdot}$ under an exponential envelope,
so the variance tends to $u-\sigma^2l_u^2/(2\rho_u)=\Sigma/(2\rho_u)$.
The case $u=v$ is the recommended strategy. The difference of the two
conditional means is
$(l_u-l_v)\int_0^te^{-a(t-s)}dQ_s+\int_t^H(k^u-k^v)(t,s)\,dQ_s$, centred
Gaussian under the common law of $Q$, with variance tending to
$\varsigma_u^2$. Hence the total variation of the records given $S=t$
tends to $\mathsf t(u)$, and its average over $S$ does too, being a
Ces\`aro mean of bounded terms. The long-run payoff of $x^u$ is $J(u)$ by
Lemma~5.8(3). Theorem~5.20 with one deviation gives \eqref{ml:eq:upper}.
For the last bound, the total variation is at most $\sqrt{1-A^2}$, where
$A$ is the Hellinger affinity of the two joint laws of mark and flow.
Given the conditional mean difference $M$ the affinity of the two
conditional laws of the mark equals
$\sqrt{2\sqrt{\bar S_u\bar S_v}/(\bar S_u+\bar S_v)}\,
\exp(-M^2/(4(\bar S_u+\bar S_v)))$, and the
Gaussian integral over $M\sim N(0,\varsigma_u^2)$ gives
$A^2=2\sqrt{\bar S_u\bar S_v}/(\bar S_u+\bar S_v+\varsigma_u^2/2)$.
\end{proof}

The lower bound of Theorem~\ref{sa:thm:small} has an eigenvalue form
that is never weaker. With $\kappa_w$, $s_w^2$, $\gamma_w$, $\eta_0$
and $\Lambda_w$ as in Sections~\ref{sa:sec:setting} and
\ref{sa:sec:bonds}, put
\begin{gather*}
 c_w=\frac{s_w^2}{Tl_w^2},\qquad
 \Gamma_w=\frac{c_w\kappa_w}2,\\
 \psi_\theta(y)=\mathbb P(|y+\tau\zeta|>\theta),\qquad
 p_0(\theta)=\gamma_{\eta_0+\tau^2}(|r|>\theta),
\end{gather*}
and let $\lambda_\theta(c)$ be the top of the spectrum in
$L^2(\gamma_w)$ of
$\kappa_ww\,\partial^2-\kappa_wy\,\partial-(c/c_w)\psi_\theta$.

\begin{theorem}[eigenvalue form of the small-bond lower bound]
\label{ml:thm:lower}
Let Assumption~5.4 hold. For $C>C_{\mathrm{flow}}(v)$,
\begin{equation}\label{ml:eq:lower}
 \fD_\infty(v,C)\ge
 \sup_{\theta>0,\;0\le c\le C-C_{\mathrm{flow}}(v)}
 \bigl[-c_w\lambda_\theta(c)-c\,p_0(\theta)\bigr],
\end{equation}
and
\begin{equation}\label{ml:eq:two}
 -c_w\lambda_\theta(c)\ge\max\Bigl\{
 -\Gamma_w\log\int e^{-c\psi_\theta/\Gamma_w}d\gamma_w,\;
 c\int\psi_\theta\,d\gamma_w-\frac{Tl_w^2\Lambda_w^2}2c^2\Bigr\},
\end{equation}
with $\Lambda_w$ the constant of Lemma~\ref{sa:lem:poisson}. Since
$\int\psi_\theta\,d\gamma_w=\gamma_{w+\tau^2}(|r|>\theta)$, the second
term in \eqref{ml:eq:two} reproduces the bound of
Theorem~\ref{sa:thm:small}, so the right side of \eqref{ml:eq:lower} is
at least the right side of \eqref{sa:eq:small:limit}; in particular it
is positive.
\end{theorem}

\begin{proof}
Let $m_t$ be the reference filter, $y=\mu-m$, $\hat e=x-b_wy$,
$B_H=\int_0^H(m-p)\,dQ$ and take the bond
$F=B_H^++Hc\,\mathbf 1_{\{|Y_S-m_S|>\theta\}}\le
H(C_{\mathrm{flow}}+c)$ (Proposition~5.7(i)). By Theorem~5.6 and
$B_H^+\ge B_H$,
\[
 \Pi_H(x)-\E_xF\le HJ(w)+h_wv_0
 -\E\int_0^H\Bigl[\frac{\hat e^2}{2T}+c\,\psi_\theta(y)\Bigr]dt,
 \qquad h_w=\frac{b_w^2}{4aT}.
\]
Now $dy=(-\kappa_wy-l_w\hat e)\,dt+dB^w$ with
$\langle B^w\rangle_t=2\kappa_wwt$, so
$\E\int\hat e^2/(2T)$ is at least $c_w$ times the relative entropy of the
law of $y$ with respect to the Ornstein--Uhlenbeck law $\mathsf R$ with
the same initial law and $\hat e=0$. The Donsker--Varadhan formula and
the Feynman--Kac bound give
\[
 -\E\int_0^H\Bigl[\frac{\hat e^2}{2T}+c\psi_\theta(y)\Bigr]dt
 \le c_w\log\E_{\mathsf R}e^{-(c/c_w)\int_0^H\psi_\theta(y)dt}
 \le Hc_w\lambda_\theta(c)+\frac{c_w}2\log\frac w{v_0}.
\]
Under $x^0$, $\E B_H^+=O(\sqrt H)$ (Proposition~5.7(iii)) and
$y=d+(l_v-l_w)U$ with the two terms independent and variance at most
$\eta_0$, as in the proof of Theorem~\ref{sa:thm:small}. Subtract $\Pi_H(x^0)\ge HJ(v)-K_v$, divide by $H$ and let
$H\to\infty$: this is \eqref{ml:eq:lower}.

The logarithmic bound in \eqref{ml:eq:two} is the Gaussian logarithmic
Sobolev inequality, as in Step~5 of the proof of
Theorem~\ref{sa:thm:residual}. For the quadratic one, let $\Phi_1$ be
the solution of
$(\kappa_ww\partial^2-\kappa_wy\partial)\Phi_1
=\int\psi_\theta d\gamma_w-\psi_\theta$ with
$|\Phi_1'|\le\Lambda_w$ given by Lemma~\ref{sa:lem:poisson}. For $\int u^2d\gamma_w=1$, integration by parts
gives
\[
 -c\int\psi_\theta u^2d\gamma_w=-c\int\psi_\theta d\gamma_w
 -2c\,\kappa_ww\int\Phi_1'uu'\,d\gamma_w .
\]
Subtracting $c_w\kappa_ww\int u'^2d\gamma_w$ and completing the square
gives the upper bound
$c_w\lambda_\theta(c)\le -c\int\psi_\theta d\gamma_w+\allowbreak c^2\kappa_ww\Lambda_w^2/c_w$, and
$\kappa_ww/c_w=Tl_w^2/2$. Positivity holds because $w>\eta_0$, so
$\int\psi_\theta d\gamma_w>p_0(\theta)$ for every $\theta>0$, and the
quadratic term is of smaller order as $c\downarrow0$.
\end{proof}

\subsection{Consequences for the bounds of
Section~\ref{mod:sa}}\label{ml:sec:cons}

\begin{corollary}[the analytic bounds as statements about the limit]
\label{ml:cor:combined}
Under Assumption~5.4 and Convention~\ref{sa:conv:rand}, for every
$C\ge0$:
\begin{enumerate}
\item $\fD_\infty(v,C)=\lim_{H\to\infty}\inf_{x\ \mathrm{admissible}}
 \bigl[(G(v)-g_H(x))+C\,\TV(P_x,P_0)\bigr]$;
\item every bound on $\liminf_H\fD_H$ or $\limsup_H\fD_H$ in
 Corollary~\ref{sa:cor:trunc}, Theorems~\ref{sa:thm:small} and
 \ref{sa:thm:upper} and Corollary~\ref{sa:cor:scaling} is a bound on
 $\fD_\infty$;
\item $\fD_\infty(v,C)<0$ for $C<\Rsb_\infty(v,0)-G(v)$,
 $\fD_\infty(v,C)>0$ for $C>C_{\mathrm{flow}}(v)$,
 $\fD_\infty(v,C)<G(v)$ for $C<J'(v)/\bar\kappa$, and
 $\fD_\infty(v,C)\uparrow G(v)$ as $C\to\infty$, with
 $G(v)-\fD_\infty(v,C)\le M_\theta e^{-\theta C}$ for every
 $\theta<\theta^*_v$.
\end{enumerate}
\end{corollary}

\begin{proof}
(1) is Theorem~\ref{sa:thm:duality} at each $H$ and
Theorem~\ref{ml:thm:limit}. (2) follows from
Theorem~\ref{ml:thm:limit}. (3) collects
Theorem~\ref{ml:thm:zero}, Theorem~\ref{sa:thm:small},
Theorem~\ref{sa:thm:upper} and Corollary~\ref{sa:cor:trunc};
monotonicity in $C$ is Corollary~\ref{ml:cor:prop}(2).
\end{proof}

\subsection{Benchmark evaluation and status of the open problems}
\label{ml:sec:num}

Table~\ref{ml:tab:bench} evaluates the formulas of this section, and
in its last row the constant of Corollary~\ref{tk:cor:fekete}, at the
benchmark of Remark~5.17 with $\tau=0.10$ and $C=0.05$, at three
points of $I=[0.18,0.22]$. The entries are evaluations in ordinary
floating point. They are not interval certificates and they are not a
sweep of $I$. Entries are rounded to the digits shown, except the
eigenvalue lower bound at $v=0.22$, which is truncated downward from
$0.0020377$ so that the printed number remains a lower bound.

\begin{table}[ht]
\centering
\caption{Analytic bounds on $\fD_\infty(v,0.05)$ at the benchmark
calibration, evaluated in ordinary floating point. For comparison, the
interval certificate \eqref{eq:vt:bracket} encloses
$\lim_H\inf_{v\in I}\fD_H(v,0.05)$ in $[0.0073977,0.0109829]$.}
\label{ml:tab:bench}
\small
\begin{tabular}{@{}lccc@{}}
\toprule
 & $v=0.18$ & $v=0.20$ & $v=0.22$\\
\midrule
break-even floor $\Rsb_\infty(v,0)-G(v)$ & $0.00307$ & $0.00264$ & $0.00224$\\
break-even ceiling $C_{\mathrm{flow}}(v)$ & $0.04270$ & $0.03952$ & $0.03631$\\
lower bound, quadratic form in \eqref{ml:eq:two} & $0.001354$ & $0.001717$ & $0.001962$\\
lower bound, eigenvalue \eqref{ml:eq:lower} & $0.001376$ & $0.001761$ & $0.002037$\\
upper bound \eqref{ml:eq:upper} & $0.013915$ & $0.012410$ & $0.010993$\\
upper bound, Hellinger form & $0.019531$ & $0.017508$ & $0.015561$\\
gluing constant $\mathsf K$ of Theorem~\ref{ml:thm:block} & $3.3\times10^4$ & $2.1\times10^4$ & $1.4\times10^4$\\
transfer constant $\bar{\mathsf K}_{160}$ of Corollary~\ref{tk:cor:fekete} & $1.450$ & $1.377$ & $1.322$\\
\bottomrule
\end{tabular}
\end{table}

The upper bound \eqref{ml:eq:upper} is about four times smaller than
the value $C=0.05$ that Theorem~\ref{sa:thm:upper} gives at this
calibration, and at $v=0.22$ it agrees to six decimal places with the
two-state enclosure of Certificate~5.22. The eigenvalue form improves
the lower bound of Theorem~\ref{sa:thm:small} by a few percent and
stays below the earlier certified lower endpoint $0.00484$. Both analytic
bounds are consistent with the certificate and weaker than it at this
calibration; their content is that they hold for all parameters. The
lower bound of Theorem~\ref{ob:thm:main} also holds for all parameters.
With the kernel and the test of Section~\ref{ob:sec:num} its right-hand
side is enclosed at $0.0073977$ or above on $I$, exceeding the earlier
certified lower endpoint $0.00484$
(Certificate~\ref{ob:num:bench}, Remark~\ref{ob:rem:status}).

\begin{remark}[status of the open problems of
Chapter~\ref{sec:timing}]\label{ml:rem:status}
The items refer to Remark~5.27.
\begin{enumerate}
\item \emph{Closed.} The strong half of the minimax relation
 behind Theorem~5.20: Theorem~\ref{sa:thm:duality}, at every finite
 horizon, with mixtures identified with admissible strategies by
 Convention~\ref{sa:conv:rand}. The existence of an optimal bond at
 every finite horizon and its form, noted as proved in item (a): Theorem~\ref{sa:thm:saddle}. The existence of
 $\lim_H\fD_H(v,C)$ and of $\lim_H\inf_{v\in I}\fD_H(v,C)$, used in Remark~5.26(1): Theorem~\ref{ml:thm:limit} and
 Corollary~\ref{ml:cor:prop}(3). The carry-over of Theorem~5.14 to
 gains adapted to order flow, asserted in Remark~5.16:
 Theorem~\ref{sa:thm:adapted}, for adapted step schedules.
\item \emph{Open: the value.} The exact value of $\fD_\infty(v,C)$,
 the first half of item (a), for any $C>0$. Only the value at $C=0$
 is known (Theorem~\ref{ml:thm:zero}). It is not known whether
 $\fD_\infty$ is the value of a stationary variational problem.
\item \emph{Open: the optimal bond.} Theorem~\ref{sa:thm:saddle}
 characterises an optimal bond as a likelihood-ratio test against a
 least favourable element of a closure. No explicit optimal bond is
 known at any horizon, it is not known whether the least favourable
 element is generated by an admissible strategy, and the existence of
 an optimal stationary bond in the limit is open.
\item \emph{Open: a sharp bracket for general parameters.} The
 analytic lower and upper bounds of this section and of
 Section~\ref{sa:sec:bonds} differ by a factor between about $5$
 and $10$ at the benchmark, and the lower bound is positive only for
 $C>C_{\mathrm{flow}}(v)$, whereas the break-even size $C^*(v)$ may
 be as small as $\Rsb_\infty(v,0)-G(v)$. The earlier certified bracket of
 Certificate~5.22, with lower endpoint $0.0048387$ and ratio $2.27$,
 exists at one calibration only. The lower bound of
 Theorem~\ref{ob:thm:main} holds for all parameters; at the benchmark
 its right-hand side is certified to be at least $0.0073977$, giving
 the certified ratio $1.485$ to the upper endpoint
 (Certificate~\ref{ob:num:bench}, taking Theorem~\ref{ob:thm:main} as
 given), while for which $C$ the bound of Theorem~\ref{ob:thm:main} is
 positive has not been determined.
 A one-sided rate with a constant of order one is
 Theorem~\ref{tk:thm:main}. The reverse rate is open, and so is a
 numerical lower bound for $\fD_h$ at a finite horizon to which the
 transfer could usefully be applied (Remark~\ref{tk:rem:scope}).
\item \emph{Untouched.} Items (c) and (d) of Remark~5.27, and item
 (e), which concerns a secret audit date under the additive split of
 flow and mark accounts. Theorem~\ref{sa:thm:adapted} concerns a known
 date and does not bear on item (e).
\end{enumerate}
\end{remark}
\par\endgroup

% ===== module tk: sharp finite-to-infinite horizon transfer for the single bond =====
\begingroup
\providecommand{\E}{}\renewcommand{\E}{\mathbb E}
\providecommand{\R}{}\renewcommand{\R}{\mathbb R}
\providecommand{\TV}{}\renewcommand{\TV}{\operatorname{TV}}
\providecommand{\fD}{}\renewcommand{\fD}{\mathfrak D}
\providecommand{\Rsb}{}\renewcommand{\Rsb}{R^{\mathrm{sb}}}
\providecommand{\cG}{}\renewcommand{\cG}{\mathcal G}
\section{A transfer constant of order one for the single bond}\label{tk:sec}

Theorem~\ref{ml:thm:block} gives
$\Rsb_\infty\le\Rsb_h+\mathsf K/h$ with a constant $\mathsf K$ between
$1.4\times10^4$ and $3.3\times10^4$ at the benchmark, which is too
large to carry any finite-horizon information to the limit
(Remark~\ref{ml:rem:read}). The question of this section is how small
the constant can be made. Two estimates in the gluing proof are
replaced by exact identities: the cost of copying a control to a fresh
start is a cross moment of the control with the mispricing at the block
start, and the sum of these cross moments over all block starts is a
single time integral (Lemma~\ref{tk:lem:copy}). The worst case of that
integral over all admissible strategies is a linear quadratic problem
with two states, solved by a $2\times2$ matrix inequality of Riccati
type (Lemma~\ref{tk:lem:lq}). The result is
Theorem~\ref{tk:thm:main}: for every block length $h$,
$\Rsb_\infty\le\Rsb_h+\mathsf K_{\mathrm{tr}}/h$ with an explicit
$\mathsf K_{\mathrm{tr}}$ that evaluates to about $1.1$ at the
benchmark (Numerical result~\ref{tk:num:K}). Theorem~\ref{tk:thm:storage}
is a second block inequality that passes to the limit with no error
term, for bonds whose best response is bounded uniformly in the initial
mispricing.

Three things stay open. The transfer is one sided: no inequality
$\Rsb_\infty\ge\Rsb_h-\mathsf K'/h$ is proved for $C>0$. The theorem
turns a lower bound for $\fD_h$ into a lower bound for $\fD_\infty$.
The only lower bounds for $\fD_h$ available at a finite $h$ are the
analytic ones of Section~\ref{sa:sec:bonds}, which pass to the limit
directly, so no new number for $\fD_\infty$ follows
(Remark~\ref{tk:rem:scope}). The benchmark values of the
constant are evaluations in ordinary floating point and not interval
certificates.

The notation is that of Section~\ref{ml:sec:set}, with
Assumption~5.4 and Convention~\ref{sa:conv:rand} in force, $C\ge0$
fixed, and $c_1$, $K_{\TV}$ (with $\underline u=v_0$), $K_v$, $P_-$ and
$\mathsf r$ as in Section~\ref{mod:ml}. In terms of the order rate the
mispricing equation \eqref{ml:eq:d} reads
\begin{equation}\label{tk:eq:d}
 dd_t=-(a\,d_t+l\,x_t)\,dt+dB_t,\qquad\langle B\rangle_t=s^2t .
\end{equation}
Put $P^+=P_-+q$. The identity \eqref{ml:eq:zeroid} is proved by
It\^o's formula on $[0,H]$, and the same computation on a segment
$[t_0,t_1]$ with an arbitrary square-integrable $d_{t_0}$ gives
\begin{equation}\label{tk:eq:zero}
 \Pi_{[t_0,t_1]}(x)\le(s^2P^+-kT)(t_1-t_0)
 +P^+\,\E\bigl(d_{t_0}^2-d_{t_1}^2\bigr).
\end{equation}
In this section $\lambda$ and $\lambda'$ are positive multipliers and
$\theta$ is a mixing weight; none is a price-impact coefficient or a
test threshold.

\subsection{The copying cost as a cross moment}\label{tk:sec:copy}

Fix a block length $h\le H$ and an offset $\vartheta\in[0,h)$, and let
$t_k=\vartheta+kh$ for all $k\ge0$ with $t_k<H$. Unlike in the proof of
Theorem~\ref{ml:thm:block}, the last block is kept even when
$t_k+h>H$. For an admissible $x$ let $\tilde x$ equal $x$ on $[0,H]$
and $0$ on $(H,H+h]$, with the market continued on $(H,H+h]$ by
independent Brownian increments; $d$ and $Q$ denote the continued
processes as well. Let $\varphi$ be a $[0,C]$-valued measurable
function of $(Q_{[0,h]},S,r)$ and $Q^{(k)}_s=Q_{t_k+s}-Q_{t_k}$. The
long bond $F^\vartheta$ is $0$ if $S<\vartheta$, and for
$S\in[t_k,t_k+h)$ it is $H$ times the conditional expectation of
$\varphi(Q^{(k)},S-t_k,d_S+\tau\zeta)$ given the audit record, the
increments of $Q$ after $H$ being those of $\sigma$ times an
independent Brownian motion. For a block inside $[0,H]$ nothing is
integrated out. As in the proof of Theorem~\ref{ml:thm:block},
$F=h^{-1}\int_0^hF^\vartheta\,d\vartheta$ is a measurable function of
the record with $0\le F\le HC$. With
\[
 m_k(\tilde x)=\int_0^h\E\varphi\bigl(Q^{(k)},s,d_{t_k+s}+\tau\zeta\bigr)ds
 \in[0,hC],
\]
the tower property gives
\begin{equation}\label{tk:eq:charge}
 \sum_{t_k<H}m_k(\tilde x)-hC\le\E_xF^\vartheta\le\sum_{t_k<H}m_k(\tilde x),
\end{equation}
because only the part of the last block after $H$ is missing from
$\E_xF^\vartheta$.

\begin{lemma}[copying and summation]\label{tk:lem:copy}
Let $x$ be an admissible strategy for horizon $H$, and define
$\eta_t=\int_0^te^{-a(t-r)}d_r\,dr$ for $t\ge0$ and $\eta_t=0$ for
$t<0$.
\begin{enumerate}
\item Fix a block start $t_k$, put $z=d_{t_k}$ and let $z'$ be a
 centred square-integrable random variable independent of everything
 else. Let $\Pi'_h$ be the payoff on $[0,h]$ of the control process
 $\tilde x_{t_k+\cdot}$ run from the initial mispricing $z'$ with the
 same noises. Then the order flow is $Q^{(k)}$ in both cases and
 \begin{equation}\label{tk:eq:copy}
 \Pi_{[t_k,t_k+h]}(\tilde x)=\Pi'_h
 +\E\Bigl[d_{t_k}\int_0^h\tilde x_{t_k+r}e^{-ar}\,dr\Bigr].
 \end{equation}
\item Averaged over the offset, the cross moments add up to
 \begin{equation}\label{tk:eq:sum}
 \frac1h\int_0^h\sum_{t_k<H}\E\Bigl[d_{t_k}\int_0^h
 \tilde x_{t_k+r}e^{-ar}dr\Bigr]d\vartheta
 =\frac1h\,\E\int_0^Hx_t\bigl(\eta_t-e^{-ah}\eta_{t-h}\bigr)\,dt .
 \end{equation}
\end{enumerate}
\end{lemma}

\begin{proof}
(1) By Lemma~\ref{ml:lem:copy}, with the control held fixed as a
process the two payoffs differ by
$\E[(z-z')\int_0^h\tilde x_{t_k+r}e^{-ar}dr]$. The control does not
depend on $z'$, and $z'$ is centred, so the term with $z'$ vanishes.
(2) As $\vartheta$ runs over $[0,h)$ and $k$ over the indices with
$t_k<H$, the block start $t_k$ runs over $[0,H)$ exactly once, so
$h^{-1}\int_0^h\sum_{t_k<H}f(t_k)\,d\vartheta=h^{-1}\int_0^Hf(t)\,dt$
for integrable $f$. Since $\tilde x=0$ after $H$, the left side of
\eqref{tk:eq:sum} is
$h^{-1}\int_0^H\E[d_t\int_0^{\min\{h,H-t\}}x_{t+r}e^{-ar}dr]\,dt$.
Substituting $u=t+r$ and exchanging the integrals, which is allowed
because $\E\int_0^H(x^2+d^2)\,dt<\infty$, gives
$h^{-1}\E\int_0^Hx_u\int_{\max\{0,u-h\}}^ue^{-a(u-t)}d_t\,dt\,du$,
and the inner integral is $\eta_u-e^{-ah}\eta_{u-h}$.
\end{proof}

No inequality is used. The copying cost does not involve the fresh
start $z'$, and the incomplete block at the end of the horizon leaves
no remainder in \eqref{tk:eq:sum}.

\subsection{Two a priori moments and the worst cross
moment}\label{tk:sec:lq}

Let $\lambda_{\max}=\mathsf r^2/(2Tl^2)$ and, for
$0<\lambda'\le\lambda_{\max}$, let $P_{\lambda'}$ be the smaller root of
$2Tl^2P^2-2\kappa P+J'(v)+\lambda'=0$; the roots are real because
$\kappa^2-2Tl^2J'(v)=\mathsf r^2$, and $P_{\lambda'}>0$. Define
\begin{equation}\label{tk:eq:nustar}
 \nu_*=\min_{0<\lambda'\le\lambda_{\max}}
 \frac{s^2(P_{\lambda'}+q)-kT-J(v)+C}{\lambda'},\qquad
 X_*=2b^2\nu_*+4T\bigl(J'(v)(\nu_*-v)+C\bigr).
\end{equation}
The minimum exists because the quotient is continuous and tends to
infinity as $\lambda'\downarrow0$: its numerator tends to
$\Rsb_\infty(v,0)+C>0$ (Theorem~\ref{ml:thm:zero}).

\begin{lemma}[a priori moments]\label{tk:lem:apriori}
Let $x$ be admissible for horizon $H$ with $g_H(x)\ge-C$, and
$\nu=H^{-1}\E\int_0^Hd_t^2\,dt$. Then, with constants $c',c''$ that
depend only on the parameters,
\[
 \nu\le\nu_*+\frac{c'}H,\qquad
 \frac1H\,\E\int_0^Hx_t^2\,dt\le X_*+\frac{c''}H .
\]
\end{lemma}

\begin{proof}
Fix $\lambda'\in(0,\lambda_{\max}]$ and write $P=P_{\lambda'}$. The
first display in the proof of Lemma~\ref{ml:lem:diss} and It\^o's
formula for $Pd^2$ along \eqref{ml:eq:d} give
\begin{multline*}
 \Pi_H(x)+\lambda'\,\E\int_0^Hd^2dt=H\bigl(s^2(P+q)-kT\bigr)
 -\frac1{2T}\E\int_0^H(e_t+2TPl\,d_t)^2dt\\
 +\bigl(2Tl^2P^2-2\kappa P+J'(v)+\lambda'\bigr)\E\int_0^Hd^2dt
 -(P+q)\,\E\bigl(d_H^2-d_0^2\bigr),
\end{multline*}
and the third term vanishes. With $\Pi_H(x^0)\ge HJ(v)-K_v$ and
$g_H(x)\ge-C$ this yields
$\lambda'\nu\le s^2(P+q)-kT-J(v)+C+((P+q)v_0+K_v)/H$. Take
for $\lambda'$ a minimiser in \eqref{tk:eq:nustar}. For the second
bound, the first display in the proof of Lemma~\ref{ml:lem:diss} and
$J(v)=J'(v)v+qs^2-kT$ give
\[
 g_H(x)\le J'(v)(\nu-v)-\frac1{2TH}\E\int_0^He_t^2\,dt
 +\frac{qv_0+K_v}H ,
\]
so $H^{-1}\E\int_0^He^2\le2T(J'(v)(\nu-v)+C)+O(1/H)$. Now use
$x^2\le2e^2+2b^2d^2$, the first bound and $J'(v)>0$.
\end{proof}

Let
\[
 \mathsf A=\begin{pmatrix}-a&0\\1&-a\end{pmatrix},\qquad
 \mathsf u=\begin{pmatrix}-l\\0\end{pmatrix},\qquad
 \mathsf c_\lambda=\begin{pmatrix}1\\ \lambda\end{pmatrix},\qquad
 e_1=\begin{pmatrix}1\\0\end{pmatrix}.
\]

\begin{lemma}[the worst cross moment]\label{tk:lem:lq}
Let $\lambda>0$ and $\omega\ge0$, and let $N$ be a symmetric positive
semidefinite $2\times2$ matrix with
\begin{equation}\label{tk:eq:ric}
 \lambda\omega\,e_1e_1^\top+N\mathsf A+\mathsf A^\top N
 +\frac T2\,(\mathsf c_\lambda+2N\mathsf u)
 (\mathsf c_\lambda+2N\mathsf u)^\top\preceq0 .
\end{equation}
Put $\mathsf V=s^2N_{11}-kT-J(v)$. Then for every $H>0$ and every $x$
admissible for horizon $H$,
\begin{equation}\label{tk:eq:lq}
 g_H(x)+\frac\lambda H\,\E\int_0^H\bigl(x_t\eta_t+\omega\,d_t^2\bigr)dt
 \le\mathsf V+\frac{N_{11}v_0+K_v}H .
\end{equation}
\end{lemma}

\begin{proof}
The pair $y=(d,\eta)^\top$ satisfies
$dy=(\mathsf Ay+\mathsf ux)\,dt+e_1\,dB$ by \eqref{tk:eq:d}, with
$y_0=(d_0,0)^\top$. Write $\mathsf g=\mathsf c_\lambda+2N\mathsf u$ and
let $\mathsf R$ be the left side of \eqref{tk:eq:ric}. The drift of
$y^\top Ny$ is $2y^\top N(\mathsf Ay+\mathsf ux)+s^2N_{11}$, and
completing the square in $x$ gives the pointwise identity
\[
 x(d+\lambda\eta)-\frac{x^2}{2T}+\lambda\omega\,d^2
 +2y^\top N(\mathsf Ay+\mathsf ux)
 =y^\top\mathsf Ry-\frac1{2T}\bigl(x-T\mathsf g^\top y\bigr)^2
 \le0 .
\]
Since $\E\int_0^H(x^2+|y|^2)\,dt<\infty$, the stochastic integral in
It\^o's formula for $y^\top Ny$ is a martingale. Taking expectations,
\[
 \Pi_H(x)+\lambda\,\E\int_0^H\bigl(x\eta+\omega d^2\bigr)dt
 \le H(s^2N_{11}-kT)+N_{11}v_0-\E\bigl[y_H^\top Ny_H\bigr],
\]
and the last term is nonpositive. Subtract
$\Pi_H(x^0)\ge HJ(v)-K_v$ (Corollary~5.10) and divide by $H$.
\end{proof}

Equality in \eqref{tk:eq:ric} is the stationary Riccati equation of the
problem of maximising the long-run average of
$x(d+\lambda\eta)-x^2/(2T)+\lambda\omega d^2$, and its stabilising
solution gives the smallest $\mathsf V$. The lemma is stated with an
inequality because that is all the proof uses: for a given matrix $N$,
condition \eqref{tk:eq:ric} and $N\succeq0$ are sign conditions on
diagonal entries and determinants of $2\times2$ matrices, and no
equation has to be solved exactly. For $\lambda=0$ and
$N=P^+e_1e_1^\top$ the left side of \eqref{tk:eq:ric} vanishes, since
$P^+$ is a root of $2Tl^2P^2-2(a+Tl)P+T/2=0$; then
$\mathsf V=\Rsb_\infty(v,0)$ (Theorem~\ref{ml:thm:zero}) and
\eqref{tk:eq:lq} is \eqref{tk:eq:zero} on $[0,H]$.

\begin{lemma}[sign of the value]\label{tk:lem:sign}
In Lemma~\ref{tk:lem:lq}, $\mathsf V\ge0$.
\end{lemma}

\begin{proof}
Apply \eqref{tk:eq:lq} to $x=x^0$, for which $g_H=0$. Under $x^0$ the
mispricing solves $dd_t=-(a+l\alpha_t)d_t\,dt+dB_t$ with
$\alpha_t=\sigma^2l/V_t>0$ and $x^0_t=\alpha_td_t$, so
$\E[d_td_r]\ge0$ for $r\le t$ and $\E[x^0_t\eta_t]\ge0$. Hence
$0\le\mathsf V+(N_{11}v_0+K_v)/H$ for every $H$.
\end{proof}

\subsection{The transfer theorem}\label{tk:sec:main}

Define, for $u\ge0$ and $\nu\ge0$,
\[
 \mathsf f(u)=\begin{cases}u,&u\le1,\\1+\log u,&u>1,\end{cases}
 \qquad
 \mathsf B(\nu)=\frac Ca\,\mathsf f\Bigl(\frac{\sqrt{\nu+v_0}}
 {\tau\sqrt{2\pi}}\Bigr),\qquad
 \epsilon_h=\frac{e^{-ah}}a\sqrt{\nu_*X_*}.
\]
The function $\mathsf f$ is continuously differentiable, concave,
nondecreasing and nonnegative, and
$\int_0^\infty\min\{1,ue^{-ar}\}\,dr=\mathsf f(u)/a$. Hence
$\mathsf B$ is continuously differentiable, concave, nondecreasing and
nonnegative on $[0,\infty)$.

\begin{theorem}[finite-to-infinite transfer]\label{tk:thm:main}
Let Assumption~5.4 hold and $C\ge0$. Let $h>0$, $\lambda>0$,
$\hat\nu\ge0$ and $\omega=\mathsf B'(\hat\nu)$, and let $N$ and
$\mathsf V$ be as in Lemma~\ref{tk:lem:lq} for this $\lambda$ and
$\omega$. Put
\[
 \mathsf a_h=c_1+\epsilon_h+\mathsf B(\hat\nu)-\omega\hat\nu,\qquad
 \mathsf K_{\mathrm{tr}}=\mathsf a_h+\frac{C+\mathsf V-\Rsb_h}{\lambda}.
\]
Then
\begin{equation}\label{tk:eq:main}
 \Rsb_\infty\le\frac{\lambda h\,(\Rsb_h+\mathsf a_h/h)+C+\mathsf V}
 {1+\lambda h}
 =\Rsb_h+\frac{\lambda\,\mathsf K_{\mathrm{tr}}}{1+\lambda h}.
\end{equation}
In particular, if $\mathsf K_{\mathrm{tr}}\ge0$ then
$\Rsb_\infty\le\Rsb_h+\mathsf K_{\mathrm{tr}}/h$, that is,
$\fD_\infty\ge\fD_h-\mathsf K_{\mathrm{tr}}/h$. The middle term of
\eqref{tk:eq:main} is nondecreasing in $\Rsb_h$, so the inequality
remains true when $\Rsb_h$ is replaced by any upper bound for it.
\end{theorem}

\begin{proof}
The equality in \eqref{tk:eq:main} is algebra. Fix $\varepsilon>0$ and
a block bond $F_h=h\varphi$ for horizon $h$ with
$\Phi_h(F_h)\le\Rsb_h+\varepsilon$, so that \eqref{ml:eq:U} holds, and
let $F$ be the long bond of Section~\ref{tk:sec:copy}. Let $x$ be
admissible for horizon $H\ge h$ and
\[
 \mathsf L=g_H(x)-\frac{\E_xF-\E_0F}H .
\]
Since $0\le F\le HC$, $\mathsf L\le g_H(x)+C$. If $g_H(x)<-C$ then
$\mathsf L<0$, and the right side of \eqref{tk:eq:main} is nonnegative
by Lemma~\ref{tk:lem:sign}; so assume $g_H(x)\ge-C$. Terms written $o(1)$ tend to $0$ as $H\to\infty$,
uniformly in $x$, for fixed $h$ and $\varepsilon$.

\emph{One block against a deviator.} Fix $\vartheta$ and a block start
$t_k<H$, and draw $z'\sim N(0,v_0)$ independent of everything. As in
the proof of Theorem~\ref{ml:thm:block}, the process
$\tilde x_{t_k+\cdot}$ started from $z'$, with the past of the long
problem as randomisation, is admissible for horizon $h$; this includes
the last block, on which $\tilde x$ vanishes after $H$. Its mispricing
is $d_{t_k+r}-e^{-ar}(z-z')$ with $z=d_{t_k}$. By \eqref{ml:eq:U} and
$\Pi_h(x^0)\le hJ(v)$, its payoff $\Pi'_h$ and charge $m'_k$ satisfy
$\Pi'_h-m'_k\le h(\Rsb_h+\varepsilon+J(v))-\E_0F_h$. The total
variation between $N(\Delta,\tau^2)$ and $N(0,\tau^2)$ is at most
$\min\{1,|\Delta|/(\tau\sqrt{2\pi})\}$, so, conditioning on everything
except $\zeta$ and integrating over the mark date,
\[
 m'_k\le m_k(\tilde x)+\frac Ca\,
 \E\,\mathsf f\Bigl(\frac{|z'-z|}{\tau\sqrt{2\pi}}\Bigr)
 \le m_k(\tilde x)+\mathsf B\bigl(\E d_{t_k}^2\bigr),
\]
by Jensen's inequality for the concave nondecreasing $\mathsf f$ and
$\E(z'-z)^2=v_0+\E d_{t_k}^2$. With \eqref{tk:eq:copy},
\begin{equation}\label{tk:eq:oneblock}
\begin{aligned}
 \Pi_{[t_k,t_k+h]}(\tilde x)-m_k(\tilde x)\le{}&
 h\bigl(\Rsb_h+\varepsilon+J(v)\bigr)-\E_0F_h
 +\mathsf B\bigl(\E d_{t_k}^2\bigr)\\
 &+\E\Bigl[d_{t_k}\int_0^h\tilde x_{t_k+r}e^{-ar}dr\Bigr].
\end{aligned}
\end{equation}

\emph{The recommended strategy.} Under the long $x^0$, a block inside
$[0,H]$ is the closed loop started from $N(0,V_{t_k})$ with
$V_{t_k}\in[v_0,v]$, and its charge is at most $\E_0F_h+c_1$ by
Lemma~\ref{ml:lem:var}. There are at most $H/h$ such blocks, and the
last block is charged at most $hC$. Hence
$\E_0F^\vartheta\le n_\vartheta\E_0F_h+Hc_1/h+hC$, where $n_\vartheta$
is the number of blocks inside $[0,H]$.

\emph{Assembly.} The payoff splits as
\[
 \Pi_H(x)=\Pi_{[0,\vartheta]}(x)
 +\sum_{t_k<H}\Pi_{[t_k,t_k+h]}(\tilde x)+kT\,(t_{\max}+h-H),
\]
where $t_{\max}$ is the last block start, because $\tilde x=0$ earns
$-kT$ per unit time after $H$. The first term is at most
$s^2P^+h+P^+v_0$ by \eqref{tk:eq:zero} and the last is at most $kTh$.
Sum \eqref{tk:eq:oneblock} over $k$ and use \eqref{tk:eq:charge}. The
number of blocks is at least $n_\vartheta$ and at most $H/h+1$, the
bracket $\Rsb_h+\varepsilon+J(v)$ is positive and $\E_0F_h\ge0$, so
the terms $-\E_0F_h$ absorb the term $n_\vartheta\E_0F_h$ in the bound
for $\E_0F^\vartheta$. Average over $\vartheta$. By
the counting identity in the proof of Lemma~\ref{tk:lem:copy} and
Jensen's inequality for the concave $\mathsf B$,
\[
 \frac1h\int_0^h\sum_{t_k<H}\mathsf B\bigl(\E d_{t_k}^2\bigr)d\vartheta
 =\frac1h\int_0^H\mathsf B\bigl(\E d_t^2\bigr)dt
 \le\frac Hh\,\mathsf B(\nu),
\]
and the cross moments are given by \eqref{tk:eq:sum}. Put
$\Xi_H=H^{-1}\E\int_0^Hx_t\eta_t\,dt$. By the Cauchy--Schwarz
inequality, Young's inequality
$\int_0^H\eta^2\le a^{-2}\int_0^Hd^2$ and Lemma~\ref{tk:lem:apriori},
\[
 \frac1H\Bigl|\E\int_0^Hx_te^{-ah}\eta_{t-h}\,dt\Bigr|
 \le\frac{e^{-ah}}a\Bigl(\frac1H\E\int_0^Hx^2\Bigr)^{1/2}\nu^{1/2}
 \le\epsilon_h+o(1).
\]
Subtracting $\Pi_H(x^0)\ge HJ(v)-K_v$ and dividing by $H$,
\begin{equation}\label{tk:eq:first}
 \mathsf L\le\Rsb_h+\varepsilon
 +\frac{c_1+\mathsf B(\nu)+\Xi_H+\epsilon_h}h+o(1).
\end{equation}

\emph{Mixing.} By concavity,
$\mathsf B(\nu)\le\mathsf B(\hat\nu)+\omega(\nu-\hat\nu)$. Let
$\theta=1/(1+\lambda h)$, so that $(1-\theta)/h=\theta\lambda$, and
combine \eqref{tk:eq:first} with weight $1-\theta$ and
$\mathsf L\le g_H(x)+C$ with weight $\theta$:
\[
 \mathsf L\le(1-\theta)\Bigl(\Rsb_h+\varepsilon+\frac{\mathsf a_h}h\Bigr)
 +\theta C+\theta\bigl[g_H(x)+\lambda(\Xi_H+\omega\nu)\bigr]+o(1).
\]
By Lemma~\ref{tk:lem:lq} the bracket is at most $\mathsf V+o(1)$.
Taking the supremum over $x$ bounds $\Rsb_H\le\Phi_H(F)$. Let
$H\to\infty$ and then $\varepsilon\downarrow0$.
\end{proof}

\begin{corollary}[a constant that does not involve the block
value]\label{tk:cor:fekete}
Under the hypotheses of Theorem~\ref{tk:thm:main} put
$\bar{\mathsf K}_h=\mathsf a_h+(C+\mathsf V)/\lambda$. Then
$\bar{\mathsf K}_h\ge0$, $h\mapsto\bar{\mathsf K}_h$ is nonincreasing,
and for every $h_0>0$
\[
 \Rsb_\infty=\inf_{h\ge h_0}\Bigl(\Rsb_h+\frac{\bar{\mathsf K}_{h_0}}h\Bigr),
 \qquad\text{so that}\qquad
 \fD_h\le\fD_\infty+\frac{\bar{\mathsf K}_{h_0}}h\quad(h\ge h_0).
\]
\end{corollary}

\begin{proof}
$\mathsf V\ge0$ by Lemma~\ref{tk:lem:sign}, and
$\mathsf B(\hat\nu)-\omega\hat\nu\ge\mathsf B(0)\ge0$ by concavity, so
$\bar{\mathsf K}_h\ge0$. Only $\epsilon_h$ depends on $h$, and it
decreases. Since $\Rsb_h\ge0$ (Proposition~5.19(1)),
$\mathsf K_{\mathrm{tr}}\le\bar{\mathsf K}_h\le\bar{\mathsf K}_{h_0}$
for $h\ge h_0$, and \eqref{tk:eq:main} gives
$\Rsb_\infty\le\Rsb_h+\bar{\mathsf K}_{h_0}/h$. The infimum is attained
in the limit $h\to\infty$ by Theorem~\ref{ml:thm:limit}.
\end{proof}

\begin{remark}[where the factor $10^4$ was lost]\label{tk:rem:why}
The proof of Theorem~\ref{ml:thm:block} bounds the copying cost by
$\E[|z'-z|A_k]$, splits it by Young's inequality into
$a^{-1}\int_0^he^{-as}x^2ds$ and second moments, bounds $x^2$ by
$\mathsf m(d^2+e^2)$, and controls these by the dissipation constant
$\delta\approx0.01$ of Lemma~\ref{ml:lem:diss}. The factor
$\mathsf m/(a^2\delta)$ accounts for almost all of
$\mathsf K\approx2\times10^4$. In \eqref{tk:eq:copy} the cost is a
cross moment with the block start and has no term in $z'$; in
\eqref{tk:eq:sum} the end blocks leave no remainder; and in
Lemma~\ref{tk:lem:lq} the worst case of the cross moment is computed
jointly with the payoff, so that no dissipation constant enters. The
bond-replacement term $c_0\,\E|z'-z|$ of Lemma~\ref{ml:lem:copy}, which
is linear in the shift, is replaced by the logarithmic
$\mathsf B$, which uses that a total variation is at most $1$. The
ingredients (block gluing, a verification argument for a linear
quadratic problem, mixing with a trivial bound) are standard; no claim
of novelty is made for the method.
\end{remark}

\subsection{A block inequality with no transfer error}
\label{tk:sec:storage}

Theorem~\ref{tk:thm:main} compares the limit with the block problem
started from the prior $N(0,v_0)$, and the error $\mathsf
K_{\mathrm{tr}}/h$ pays for the wrong start. A block problem that
controls every start needs no such payment. Consider the market on
$[0,h]$ with a $\sigma$-field $\cG_0$ independent of the Brownian
motions, a $\cG_0$-measurable square-integrable initial mispricing
$z$, and a control $x$ that is progressively measurable for the
filtration generated by $\cG_0$ and the noises, with
$\E\int_0^hx^2dt<\infty$; $d$ solves \eqref{tk:eq:d} from $d_0=z$. For
a $[0,C]$-valued measurable $\varphi$ of $(Q_{[0,h]},S,r)$ put
\begin{align*}
 \mathsf S_h(\varphi)&=\sup_{\cG_0,z,x}\frac1h\Bigl\{
 \E\int_0^h\Bigl[x_td_t-\frac{x_t^2}{2T}-kT
 -\varphi\bigl(Q,t,d_t+\tau\zeta\bigr)\Bigr]dt
 +P^+\,\E\bigl(d_h^2-z^2\bigr)\Bigr\},\\
 \mathsf c_h(\varphi)&=\frac1h\int_0^h
 \E^v_0\,\varphi\bigl(Q,t,d_t+\tau\zeta\bigr)\,dt ,
\end{align*}
where $\E^v_0$ refers to the recommended closed loop started from
$d_0\sim N(0,v)$, for which $x^0=b\,d$. By \eqref{tk:eq:zero},
$\mathsf S_h(\varphi)\le s^2P^+-kT$.

\begin{theorem}[storage inequality]\label{tk:thm:storage}
Let Assumption~5.4 hold and $C\ge0$. For every $h>0$ and every
$[0,C]$-valued measurable $\varphi$,
\[
 \Rsb_\infty(v,C)\le\mathsf S_h(\varphi)+\mathsf c_h(\varphi)-J(v).
\]
\end{theorem}

\begin{proof}
Use the long bond of Section~\ref{tk:sec:copy} built from $\varphi$,
and let $x$ be admissible for horizon $H$. For a block start $t_k<H$
take $\cG_0=\cG_{t_k}$ and $z=d_{t_k}$. The definition of
$\mathsf S_h$ gives, without a copy,
\[
 \Pi_{[t_k,t_k+h]}(\tilde x)-m_k(\tilde x)\le h\,\mathsf S_h(\varphi)
 +P^+\,\E\bigl(d_{t_k}^2-d_{t_k+h}^2\bigr).
\]
By \eqref{tk:eq:zero},
$\Pi_{[0,\vartheta]}(x)\le(s^2P^+-kT)\vartheta+P^+(v_0-\E d_\vartheta^2)$.
In the sum over the initial piece and all blocks the terms
$\E d_{t_k}^2$ cancel, and what is left is at most
$P^+v_0+s^2P^+h$. With \eqref{tk:eq:charge} and the payoff
decomposition in the proof of Theorem~\ref{tk:thm:main},
\[
 \Pi_H(x)-\E_xF^\vartheta\le n'_\vartheta h\,\mathsf S_h(\varphi)
 +P^+v_0+(s^2P^++kT+C)h,
\]
where $n'_\vartheta$ is the number of block starts in $[0,H)$. Under
the long $x^0$, a block inside $[0,H]$ starts from the variance
$V_{t_k}$ with $v-V_{t_k}=(v-v_0)e^{-2at_k}$. The proof of
Lemma~\ref{ml:lem:var} uses the bound
$|V^u_t-V^{u'}_t|\le(v-\underline u)e^{-2at}$ where
$|u-u'|e^{-2at}$ is available, and with $u=V_{t_k}$, $u'=v$ and
$\underline u=v_0$ it shows that the charge of the block differs from
$h\,\mathsf c_h(\varphi)$ by at most $c_1e^{-2at_k}$. These errors are
summable in $k$, and the last block is charged at most $hC$. Hence
$\E_0F^\vartheta\le n'_\vartheta h\,\mathsf c_h(\varphi)
+c_1/(1-e^{-2ah})+hC$. Subtract $\Pi_H(x^0)\ge HJ(v)-K_v$, divide by
$H$, average over $\vartheta$, and use $n'_\vartheta h/H\to1$. The
bound is uniform in $x$, so it bounds $\Rsb_H\le\Phi_H(F)$ in the limit.
\end{proof}

For $\varphi=0$ the inequality is an equality: it reads
$\Rsb_\infty(v,0)\le s^2P^+-kT-J(v)$, which is the value in
Theorem~\ref{ml:thm:zero}. A finite-horizon computation that bounds
the best response to an explicit bond, uniformly in the initial
mispricing and with the terminal weight $P^+d_h^2$, therefore
transfers to the infinite horizon as it stands. Whether
$\inf_\varphi[\mathsf S_h(\varphi)+\mathsf c_h(\varphi)]-J(v)$
converges to $\Rsb_\infty(v,C)$ as $h\to\infty$ is not decided.

\subsection{Benchmark evaluation and scope}\label{tk:sec:num}

\begin{numresult}[the transfer constant at the benchmark]
\label{tk:num:K}
At the benchmark of Remark~5.17 with $\tau=0.10$ and $C=0.05$,
evaluated in floating point at $v\in\{0.18,0.20,0.22\}$ and $h=160$:
\begin{enumerate}
\item $\nu_*=1.323$, $1.207$, $1.115$ and $X_*=134.0$, $95.3$, $69.8$,
 so $\epsilon_{160}<10^{-19}$, and $c_1=0.0122$, $0.0256$, $0.0400$.
\item For $\lambda=0.285$ and $\hat\nu=0.8$ equation
 \eqref{tk:eq:ric} has a positive definite solution with equality,
 with smallest eigenvalue about $0.0105$, and
 $\mathsf V=0.2844$, $0.2535$, $0.2295$,
 $\mathsf a_{160}=0.3367$, $0.3501$, $0.3645$. With these values
 \eqref{tk:eq:main} reads
 \[
 \fD_\infty\ge0.9785\,\fD_{160}-\mathsf d,\qquad
 \mathsf d=0.00640,\ 0.00648,\ 0.00657,
 \]
 for every value of $\fD_{160}\ge0$. The right side is positive when
 $\fD_{160}>0.0068$.
\item Minimised over $(\lambda,\hat\nu)$, the constant
 $\mathsf K_{\mathrm{tr}}$ takes the values of
 Table~\ref{tk:tab:K}. If $\fD_{160}\le0.011$ then
 $\mathsf K_{\mathrm{tr}}/160\le0.0070$ at all three values of $v$,
 that is, $\fD_\infty\ge\fD_{160}-0.0070$.
\end{enumerate}
\end{numresult}

\begin{table}[ht]
\centering
\caption{Transfer constants at the benchmark calibration with
$\tau=0.10$, $C=0.05$ and $h=160$, evaluated in ordinary floating
point. The values of $\fD_{160}$ in the second and third rows are
assumed for illustration; none has been computed.}
\label{tk:tab:K}
\small
\begin{tabular}{@{}lccc@{}}
\toprule
 & $v=0.18$ & $v=0.20$ & $v=0.22$\\
\midrule
gluing constant $\mathsf K$ of Theorem~\ref{ml:thm:block}
 & $3.3\times10^4$ & $2.1\times10^4$ & $1.4\times10^4$\\
$\mathsf K_{\mathrm{tr}}$ if $\fD_{160}=0.008$ & $1.074$ & $1.087$ & $1.101$\\
$\mathsf K_{\mathrm{tr}}$ if $\fD_{160}=0.011$ & $1.085$ & $1.098$ & $1.111$\\
$\bar{\mathsf K}_{160}$ of Corollary~\ref{tk:cor:fekete}
 & $1.450$ & $1.377$ & $1.322$\\
\bottomrule
\end{tabular}
\end{table}

The minimisers are $\lambda\approx0.282$ to $0.287$ and
$\hat\nu\approx0.77$ to $0.79$ in the second and third rows of
Table~\ref{tk:tab:K}, and $\lambda\approx0.34$ to $0.36$,
$\hat\nu\approx1.00$ to $1.17$ in the last row. The fixed choice
$(\lambda,\hat\nu)=(0.285,0.8)$ of item~(2) is within $10^{-4}$ of the
minimum in the second and third rows and is not close to optimal for
the last row, where it gives $1.510$, $1.415$ and $1.345$. Every
admissible pair gives a valid bound, so the optimisation need not be
exact. The Riccati equation was solved by Newton's method at 40 digits
with residual below $10^{-40}$, and independently from the stable
invariant subspace of the Hamiltonian matrix in double precision; the inputs $T$ and $v_0$ of the calibration are
themselves rounded, the infimum in \eqref{tk:eq:nustar} is located by
a numerical search, and no step is enclosed in interval arithmetic.
The constant is not claimed to be optimal. At $C=0$, where
$\Rsb_h(v,0)$ is the solution of a scalar Riccati differential equation
and $\Rsb_\infty(v,0)$ is given by Theorem~\ref{ml:thm:zero}, the true
difference $h(\Rsb_\infty-\Rsb_h)$ is negative, about $-0.055$ at
$v=0.20$ for $h$ between $40$ and $160$, while the bound of
Theorem~\ref{tk:thm:main} at $\lambda=0.25$ exceeds $\Rsb_\infty$ by
between $0.45/h$ and $0.49/h$.

\begin{remark}[what the transfer delivers and what it does not]
\label{tk:rem:scope}
The certificates referred to are those of Section~\ref{sec:timing:cert}.
\begin{enumerate}
\item \emph{Status.} The transfer inequality and the storage
 inequality are proved for all parameters under Assumption~5.4
 (Theorems~\ref{tk:thm:main} and~\ref{tk:thm:storage},
 Corollary~\ref{tk:cor:fekete}); the transfer inequality presupposes
 a matrix $N$ as in Lemma~\ref{tk:lem:lq}. The benchmark values in
 Numerical result~\ref{tk:num:K} are floating-point evaluations. An
 interval certificate would need enclosures of $\nu_*$, $X_*$ and
 $c_1$ and the sign checks that verify \eqref{tk:eq:ric} for a fixed
 rational $N$; this has not been carried out.
\item \emph{The transfer is conditional.} The inequality
 $\fD_\infty\ge\fD_{160}-0.0070$ bounds the limit from below by the
 deterrence gain of the single-bond problem of Definition~5.18 at
 horizon $160$, whose definition involves an infimum over all bonds
 of a supremum over all admissible strategies. No value of $\fD_h$
 has been computed at any finite $h$, neither as a certificate nor in
 floating point. The lower bounds for $\fD_h$ that are proved at
 finite $h$ are those of Section~\ref{sa:sec:bonds}, for instance
 \eqref{sa:eq:small}; that bound lies below its own limit as
 $h\to\infty$, which is the analytic lower bound of
 Theorem~\ref{sa:thm:small}, so transferring it gains nothing. The
 inequality therefore yields no new lower bound for $\fD_\infty$ at
 present. The lower bound of Theorem~\ref{ob:thm:main} is a statement
 about the limit only and gives no bound for $\fD_h$ at a finite $h$.
\item \emph{Certificate~5.24 is a different object.} The test at
 $H=160$ in Certificate~5.24 concerns one explicit sanction at
 $v=0.20$ and deviations in the Hardy class of causal linear
 strategies. It certifies that the net gain of every such deviation
 away from the recommended strategy is negative. It is not an
 enclosure of $\fD_{160}$: it does not range over bonds, and it says
 nothing about nonlinear deviations (Remark~5.26(3)). Theorem~\ref{tk:thm:main}
 cannot be applied to it, and the coincidence of the two horizons has
 no significance.
\item \emph{Comparison with the certified bracket.} The certified
 positive lower bounds for the limit at the benchmark are the earlier
 three-pole bound $0.00484$ of Certificate~5.22 and the two-account
 bound $0.0073977$ of Certificate~\ref{ob:num:bench} (which encloses
 the right-hand side of Theorem~\ref{ob:thm:main}, taking that theorem
 as given); both are obtained in the stationary limit and not by
 transfer from a finite horizon, with the qualifications of
 Remark~5.26(1) and Remark~\ref{ob:rem:status}. The upper endpoint is
 $0.01098$. If
 a bound $\fD_h\ge D$ over all admissible strategies were certified
 for an explicit bond at a finite $h$, the transfer with
 $(\lambda,\hat\nu)=(0.285,0.8)$ would exceed the analytic lower
 bounds of Table~\ref{ml:tab:bench} for $h>185$ if $D=0.008$, and it
 would exceed $0.00484$ for $h\ge345$ if $D=0.008$ and for $h\ge177$
 if $D=0.011$, at all three values of $v$. To exceed the certified
 two-account value $0.0073977$ it would need $h\ge1825$ if $D=0.008$
 and $h\ge306$ if $D=0.011$. With the constant of
 Theorem~\ref{ml:thm:block} the corresponding horizons are above
 $10^6$.
\item \emph{Open.} A reverse inequality
 $\Rsb_\infty\ge\Rsb_h-\mathsf K'/h$ for $C>0$: block deviations
 cannot simply be concatenated, because a long order-flow record can
 reveal what a short one does not. A certified lower bound for
 $\fD_h$, or for the right side of Theorem~\ref{tk:thm:storage}, with
 an explicit bond at some $h$ of a few hundred. The dependence of the
 optimal constant on $\tau$: $\mathsf B$ is of order $\log(1/\tau)$
 as $\tau\downarrow0$, against the order $1/\tau^2$ of $c_0^2$ in
 Theorem~\ref{ml:thm:block}, and the case $\tau=0$ remains excluded.
\end{enumerate}
\end{remark}
\par\endgroup

% ===== module ob: a two-account bond and a sharper lower bound for the single-bond limit =====
\begingroup
\providecommand{\E}{}\renewcommand{\E}{\mathbb E}
\providecommand{\R}{}\renewcommand{\R}{\mathbb R}
\providecommand{\fD}{}\renewcommand{\fD}{\mathfrak D}
\providecommand{\Rsb}{}\renewcommand{\Rsb}{R^{\mathrm{sb}}}
\providecommand{\cG}{}\renewcommand{\cG}{\mathcal G}
\providecommand{\cF}{}\renewcommand{\cF}{\mathcal F}
\providecommand{\obk}{}\renewcommand{\obk}{\mathsf k}
\providecommand{\obM}{}\renewcommand{\obM}{\mathsf M}
\providecommand{\obe}{}\renewcommand{\obe}{\mathsf e}
\section{A two-account bond and a sharper lower bound for the limit}\label{ob:sec}

The explicit bond of Theorem~\ref{sa:thm:small} charges the flow
statistic $B_H^+$ on every path. That reserves the amount
$C_{\mathrm{flow}}(v)$ of the cap for order flow, leaves
$C-C_{\mathrm{flow}}(v)$ for the mark, and bounds the best response to
the mark test by a quadratic expansion in the size of that test. The
question of this section is how much of the cap can be given to the
mark. The bond studied here has two accounts. The flow account charges
the whole cap when $B_H$ exceeds a small multiple of $H$ and nothing
otherwise, so that it is silent under the recommended strategy in the
limit. The mark account charges a test of one smoothed mark residual,
built from order flow before and after the audit date.
Theorem~\ref{ob:thm:main} bounds the guarantee of this bond from below,
for all parameters under Assumption~5.4 and against all admissible
strategies, by an expectation of an infimal convolution of the test
with a quadratic penalty. The proof compares every strategy, path by
path, with the strategy that follows the reference filter. It uses no
expansion in the size of the test.

At the benchmark calibration the right-hand side of
Theorem~\ref{ob:thm:main} is certified in outward-rounded interval
arithmetic to be at least $0.0073977$
(Certificate~\ref{ob:num:bench}; computed lower bound
$0.007399624127$), raising the certified lower endpoint from
$0.0048387$ of Certificate~5.22 and lowering the ratio to the
unchanged certified upper endpoint $0.0109828$ from $2.27$ to $1.485$.
The certificate takes Theorem~\ref{ob:thm:main} as given and encloses
the inputs of its right-hand side, evaluating $\operatorname{erf}$ by a
positive-term interval series with an explicit geometric remainder. The
theorem itself is asymptotic: it gives no rate and no bound at a finite
horizon, and the value of the limit and an optimal bond remain unknown
(Remark~\ref{ob:rem:status}).

The setting and the notation are those of Section~\ref{sa:sec:setting},
with Assumption~5.4 in force: the posted gain is $l_v$, $p=l_vU$ and
$m=l_wU$ with $dU_t=-aU_t\,dt+dQ_t$, $U_0=0$ (Proposition~5.7),
$y=\mu-m$, $d=\mu-p$, $\hat e=x-b_wy$, $\kappa_u=a+l_ub_u=\Sigma/u-a$
and $s_u^2=\Sigma+\sigma^2l_u^2$. The constant $b_w^2/(4aT)$ of
Section~\ref{sec:timing:charge} is written $h_w$, as in
Section~\ref{ml:sec:set}. In this section $\lambda$ is a bound for the
gain of a linear filter; it is neither a price-impact coefficient nor a
probability vector.

\subsection{A pathwise form of the empty-bond identity}
\label{ob:sec:path}

Let $\mathsf r=\sqrt{a^2+2aTl_v}$ and
\[
 P^+=\frac{a+Tl_v-\mathsf r}{2Tl_v^2},\qquad
 \kappa_0(v)=s_v^2P^+-kT-J(w).
\]
$P^+$ is the smaller root of $2Tl_v^2P^2-2(a+Tl_v)P+T/2=0$, and
$P^+=P_-+q_v$ in the notation of Theorem~\ref{ml:thm:zero}. By
\eqref{ml:eq:zero},
\begin{equation}\label{ob:eq:kappa0}
 \kappa_0(v)=\Rsb_\infty(v,0)-G(v)=-\fD_\infty(v,0)>0 .
\end{equation}
The number $\kappa_0(v)$ is the amount by which the best response to
the posted gain, when no bond is posted, exceeds $G(v)$.

\begin{lemma}[pathwise bound without a bond]\label{ob:lem:path}
Let Assumption~5.4 hold. For every admissible $x$, almost surely,
\begin{equation}\label{ob:eq:path}
 \int_0^H\Bigl[x_td_t-\frac{x_t^2}{2T}-kT\Bigr]dt
 \le H\bigl(J(w)+\kappa_0(v)\bigr)+P^+\mu_0^2+N_H ,
\end{equation}
where $N_H=2P^+\int_0^Hd_t\,dB_t$ with
$B=\sqrt\Sigma\,W^\mu-l_v\sigma W^z$, and
$\E N_H^2=4(P^+)^2s_v^2\,\E\int_0^Hd_t^2\,dt$.
\end{lemma}

\begin{proof}
The mispricing satisfies $dd_t=-(ad_t+l_vx_t)\,dt+dB_t$ with
$\langle B\rangle_t=s_v^2t$ and $d_0=\mu_0$, because $p_0=0$. By
It\^o's formula,
\[
 x_td_t\,dt-\frac{x_t^2}{2T}\,dt+d\bigl(P^+d_t^2\bigr)
 =\Bigl[(1-2P^+l_v)x_td_t-\frac{x_t^2}{2T}-2aP^+d_t^2+s_v^2P^+\Bigr]dt
 +2P^+d_t\,dB_t .
\]
Completing the square in $x_t$, the bracket equals
\[
 s_v^2P^+-\frac1{2T}\bigl(x_t-T(1-2P^+l_v)d_t\bigr)^2
 +\Bigl[\frac T2(1-2P^+l_v)^2-2aP^+\Bigr]d_t^2 ,
\]
and the last coefficient vanishes by the quadratic equation for $P^+$.
Integrate over $[0,H]$, drop the square and the term $-P^+d_H^2$, and
use $s_v^2P^+-kT=J(w)+\kappa_0(v)$. The integrand of $N_H$ is square
integrable because $\E\int_0^H(x_t^2+d_t^2)\,dt<\infty$, which gives the
second moment.
\end{proof}

Taking expectations in \eqref{ob:eq:path} gives the upper half of the
first equality in \eqref{ml:eq:zero}. What is used below is that the
inequality holds on every path, so that it can be applied on an event.

\subsection{The bond}\label{ob:sec:bond}

Fix an integer $n\ge1$, real numbers $c_0,\dots,c_n$ and positive
numbers $r_0,\dots,r_n$. The two-sided kernel
\[
 \obk(u)=c_0e^{-r_0u}\quad(u\ge0),\qquad
 \obk(u)=\sum_{j=1}^nc_je^{r_ju}\quad(u<0),
\]
defines the smoothed estimate
\[
 \hat m_t=\int_0^H\obk(t-s)\,dQ_s
 =c_0\int_0^te^{-r_0(t-s)}dQ_s+\sum_{j=1}^nc_j\int_t^He^{-r_j(s-t)}dQ_s ,
 \qquad0\le t\le H .
\]
The integrands are deterministic and smooth, so the integrals are
defined path by path through integration by parts, and
$(t,Q)\mapsto\hat m_t$ is a measurable function of $t$ and of the path
$Q_{[0,H]}$. When the dependence on the path matters it is written
$\hat m_t(Q)$. Put
\begin{gather*}
 \hat\obk(z)=\frac{c_0}{r_0+z}+\sum_{j=1}^n\frac{c_j}{r_j-z}
 \quad(\operatorname{Re}z=0),\qquad
 \Vert\obk\Vert_2^2=\frac{c_0^2}{2r_0}
 +\sum_{i,j=1}^n\frac{c_ic_j}{r_i+r_j},\\
 \mathsf b(u)=\frac{c_0}{r_0+a}+\sum_{j=1}^n\frac{c_j}{r_j+\kappa_u},
 \qquad
 \mathsf v(u)=\frac\Sigma{2a}+\sigma^2\Vert\obk\Vert_2^2
 -2\sigma^2l_u\,\mathsf b(u)\qquad(u\in\{v,w\}),
\end{gather*}
and let $\lambda>0$ satisfy
\begin{equation}\label{ob:eq:gain}
 \lambda\ge\sup_{\omega\in\R}\Bigl|\hat\obk(i\omega)\,
 \frac{a+i\omega}{\kappa_w+i\omega}\Bigr| .
\end{equation}
Lemma~\ref{ob:lem:var} below shows that $\mathsf v(u)$ is the
stationary variance of $\mu_t-\hat m_t$ when the trader follows the
filter with gain $l_u$, so $\mathsf v(u)\ge0$; $Z_u$ denotes a centred
Gaussian variable with variance $\mathsf v(u)$.

Let $\psi:\R\to[0,1]$ be measurable, $\psi_\tau(z)=\E\psi(z+\tau\zeta)$,
and
\begin{equation}\label{ob:eq:M}
 \obM_\lambda(z)=\inf_{\delta\in\R}\Bigl[\frac{\delta^2}{2T\lambda^2}
 +C\,\psi_\tau(z-\delta)\Bigr],\qquad z\in\R .
\end{equation}
The function $\psi_\tau$ is Lipschitz with constant
$\sqrt{2/\pi}/\tau$. The choice $\delta=0$ gives
$0\le\obM_\lambda\le C\psi_\tau\le C$, and the infimum may be restricted
to $|\delta|\le\lambda\sqrt{2TC}$, so $\obM_\lambda$ is continuous. For
$\lambda'\ge\lambda$,
\begin{equation}\label{ob:eq:Mmono}
 \frac{\lambda^2}{\lambda'^2}\,\obM_\lambda\le\obM_{\lambda'}
 \le\obM_\lambda ,\qquad\text{hence}\qquad
 0\le\obM_\lambda-\obM_{\lambda'}\le
 C\Bigl(1-\frac{\lambda^2}{\lambda'^2}\Bigr),
\end{equation}
because the bracket in \eqref{ob:eq:M} for $\lambda'$ is at least
$\lambda^2/\lambda'^2$ times the bracket for $\lambda$.

For $\varepsilon>0$ let $r_*=\min_{1\le j\le n}r_j$ and
$L=L_H=(\log H)/r_*$, and take $H$ so large that $2L<H$. The
\emph{two-account bond} is
\begin{equation}\label{ob:eq:bond}
 F_H=\begin{cases}
 HC,&B_H>\varepsilon H,\\
 HC\,\psi(Y_S-\hat m_S),&B_H\le\varepsilon H\ \text{and}\ S\in[L,H-L],\\
 0,&\text{otherwise,}
 \end{cases}
\end{equation}
with $B_H$ the flow statistic \eqref{eq:vt:BH}. Both $B_H$ and
$\hat m_S$ are measurable functions of $(Q_{[0,H]},S)$, so
$F_H\in\cF_H(C)$.

\subsection{The guarantee}\label{ob:sec:main}

\begin{theorem}[two-account bond]\label{ob:thm:main}
Let Assumption~5.4 hold and $C\ge0$. For every kernel $\obk$ as above,
every $\lambda$ with \eqref{ob:eq:gain} and every measurable
$\psi:\R\to[0,1]$,
\begin{equation}\label{ob:eq:main}
 \fD_\infty(v,C)=\lim_{H\to\infty}\fD_H(v,C)\ge
 \min\bigl\{\E\,\obM_\lambda(Z_w),\;C-\kappa_0(v)\bigr\}
 -C\,\E\,\psi_\tau(Z_v) .
\end{equation}
Moreover, if Assumption~5.4 holds at every point of a compact interval
$I$, then
\[
 \lim_{H\to\infty}\inf_{v\in I}\fD_H(v,C)\ge\inf_{v\in I}\Bigl[
 \min\bigl\{\E\,\obM_\lambda(Z_w),\;C-\kappa_0(v)\bigr\}
 -C\,\E\,\psi_\tau(Z_v)\Bigr].
\]
\end{theorem}

By \eqref{ob:eq:kappa0} and Theorem~\ref{ml:thm:zero},
$\fD_\infty(v,C)\le C-\kappa_0(v)$ for every bond, so the second entry
of the minimum is not a loss of the method. It enters through the flow
account: a strategy that trips the flow test pays the whole cap and can
gain at most $\kappa_0(v)$ more than $G(v)$.

The proof uses three lemmas. The first is the stationary covariance
structure of mark and order flow under a filter strategy.

\begin{lemma}[variance of the smoothed residual]\label{ob:lem:var}
Let Assumption~5.4 hold.
\begin{enumerate}
\item Under the recommended strategy $x^0$,
 $\mu_t-\hat m_t$ is centred Gaussian for every $t\in[0,H]$, and
 $\sup_{L\le t\le H-L}|\operatorname{Var}_0(\mu_t-\hat m_t)
 -\mathsf v(v)|\to0$ as $H\to\infty$.
\item Let $y^w$ solve
 $dy^w_t=-\kappa_wy^w_t\,dt+\sqrt\Sigma\,dW^\mu_t-l_w\sigma\,dW^z_t$,
 $y^w_0=\mu_0$, and put
 \[
 Q^w_t=\int_0^tb_wy^w_s\,ds+\sigma W^z_t,\qquad
 \obe_t=\mu_t-\hat m_t(Q^w).
 \]
 Then $Q^w$ is the order flow of the admissible strategy $x=b_wy$, for
 which $\hat e\equiv0$ and $y=y^w$. The process $\obe$ is centred
 Gaussian,
 $\sup_{L\le t\le H-L}|\operatorname{Var}\obe_t-\mathsf v(w)|\to0$ as
 $H\to\infty$, and there are constants $c,\vartheta>0$, independent of
 $H$, with $|\operatorname{Cov}(\obe_s,\obe_t)|\le ce^{-\vartheta|t-s|}$
 for all $s,t\in[0,H]$.
\end{enumerate}
In statement~(1) the convergence is uniform for $v$ in a compact
interval on which Assumption~5.4 holds (statement~(2) does not depend
on $v$).
\end{lemma}

\begin{proof}
(1) By Lemma~5.8 with $\tilde l\equiv l_v$, under $x^0$ the triple
$(\mu,p,Q)$ is Gaussian, $Q/\sigma$ is a Brownian motion,
$p_t=l_v\int_0^te^{-a(t-s)}dQ_s$ is the conditional mean of $\mu_t$
given $\cF^Q_t$, and $d_t=\mu_t-p_t$ is independent of $\cF^Q_t$ with
variance $V_t=v-(v-v_0)e^{-2at}$. For $s<t$ the It\^o isometry gives
$\operatorname{Cov}(\mu_t,dQ_s)=\sigma^2l_ve^{-a(t-s)}ds$. For $s>t$,
$dQ_s=\sigma^2l_vV_s^{-1}d_s\,ds+\sigma\,dW^z_s$, the increment $dW^z_s$
is independent of $\mu_t$, and
$\E[\mu_td_s]=\E[d_td_s]$ because $p_t$ is $\cF^Q_s$-measurable. Under
$x^0$ the mispricing solves
$dd_s=-(a+\sigma^2l_v^2/V_s)d_s\,ds+dB_s$, so
\[
 \operatorname{Cov}(\mu_t,dQ_s)=\sigma^2l_v\,\frac{V_t}{V_s}
 \exp\Bigl(-\int_t^s\Bigl(a+\frac{\sigma^2l_v^2}{V_r}\Bigr)dr\Bigr)ds
 \qquad(s>t).
\]
Since $v_0\le V_r\le v$ and $v-V_r\le(v-v_0)e^{-2ar}$, the rate in the
exponent is at least $\kappa_v$ and differs from it by at most
$\sigma^2l_v^2(v-v_0)e^{-2ar}/v_0^2$. Hence for $t\ge L$ this covariance
density differs from $\sigma^2l_ve^{-\kappa_v(s-t)}$ by at most
$c\,e^{-2aL}e^{-\kappa_v(s-t)}$. With
$\operatorname{Var}\mu_t=\Sigma/(2a)+(v_0-\Sigma/(2a))e^{-2at}$ and
$\operatorname{Var}\hat m_t=\sigma^2\int_0^H\obk(t-s)^2ds$,
\[
 \operatorname{Var}_0(\mu_t-\hat m_t)=\operatorname{Var}\mu_t
 +\sigma^2\!\int_0^H\!\obk(t-s)^2ds
 -2\!\int_0^H\!\obk(t-s)\operatorname{Cov}(\mu_t,dQ_s),
\]
and for $L\le t\le H-L$ the three terms differ from $\Sigma/(2a)$,
$\sigma^2\Vert\obk\Vert_2^2$ and
\[
 2\sigma^2l_v\Bigl[\int_0^\infty c_0e^{-(r_0+a)u}du
 +\sum_{j=1}^n\int_0^\infty c_je^{-(r_j+\kappa_v)u}du\Bigr]
 =2\sigma^2l_v\,\mathsf b(v)
\]
by at most $c\,e^{-\min\{a,r_0,r_*\}L}$. The constants are continuous
in $v$.

(2) With $x=b_wy$ the residual of the reference filter solves
$dy=(-ay-l_wx)\,dt+\sqrt\Sigma\,dW^\mu-l_w\sigma\,dW^z$, which is the
equation of $y^w$, and $dQ=b_wy\,dt+\sigma\,dW^z$; the strategy is
admissible because the system is linear. The pair $(\mu,y^w)$ is a
linear system with constant coefficients and negative rates $-a$ and
$-\kappa_w$, driven by $(W^\mu,W^z)$ and started from $\mu_0$. The
kernel $\obk$ decays exponentially on both sides. Therefore
\[
 \obe_t=\mathsf g^0_t\,\mu_0+\int_0^H\mathsf g^\mu_t(u)\,dW^\mu_u
 +\int_0^H\mathsf g^z_t(u)\,dW^z_u
\]
with deterministic kernels that satisfy
$|\mathsf g^0_t|\le c\,e^{-\vartheta t}$ and
$|\mathsf g^\mu_t(u)|+|\mathsf g^z_t(u)|\le c\,e^{-\vartheta|t-u|}$ for
every $\vartheta<\min\{a,\kappa_w,r_0,r_*\}$ and a constant $c$
independent of $H$. This gives the Gaussian law and the covariance
bound, with $\vartheta$ halved. For the variance, consider first the
same system started from $\mu_0\sim N(0,w)$. Since
$A(w)=\sigma^2l_w^2$, Lemma~5.8 with initial variance $w$ and
$\tilde l\equiv l_w$ then has $\tilde W\equiv w$ and
$\alpha\equiv b_w$, so it describes exactly this system: $Q^w/\sigma$
is a Brownian motion, $y^w_t$ is independent of $\cF^{Q^w}_t$ with
variance $w$, and, as in (1) with $V\equiv w$,
$\operatorname{Cov}(\mu_t,dQ^w_s)$ equals
$\sigma^2l_we^{-a(t-s)}ds$ for $s<t$ and
$\sigma^2l_we^{-\kappa_w(s-t)}ds$ for $s>t$. The computation in (1)
gives $\operatorname{Var}\obe_t\to\mathsf v(w)$ uniformly on
$[L,H-L]$. Changing the variance of $\mu_0$ from $w$ to $v_0$ changes
$\operatorname{Var}\obe_t$ by $(v_0-w)(\mathsf g^0_t)^2$, which is at
most $c\,e^{-2\vartheta L}$ for $t\ge L$.
\end{proof}

The second lemma is the comparison. It is deterministic.

\begin{lemma}[shift of the smoothed residual]\label{ob:lem:shift}
Let $x$ be admissible with order flow $Q$, let $Q^w$ and $\obe$ be as
in Lemma~\ref{ob:lem:var}(2), and $\hat e=x-b_wy$. There is a constant
$c_\varrho$ that depends only on the kernel and on $(b_w,l_w,\kappa_w)$
such that, on every path, there is a measurable function $\Delta'$ on
$[L,H-L]$ with
\[
 \mu_t-\hat m_t(Q)=\obe_t-\Delta'_t\quad(L\le t\le H-L),\qquad
 \int_L^{H-L}\Delta_t'^2\,dt\le\lambda_H^2\int_0^H\hat e_t^2\,dt,
 \qquad\lambda_H=\lambda+\frac{c_\varrho}{\sqrt H} .
\]
\end{lemma}

\begin{proof}
From $dy=(-\kappa_wy-l_w\hat e)\,dt+\sqrt\Sigma\,dW^\mu-l_w\sigma\,dW^z$
and the equation of $y^w$,
$y_t-y^w_t=-l_w\int_0^te^{-\kappa_w(t-s)}\hat e_s\,ds$. Let
$\bar e=\hat e\,\mathbf 1_{[0,H]}$ and
\[
 (\mathsf G\bar e)_t=\bar e_t-b_wl_w\int_{-\infty}^te^{-\kappa_w(t-s)}
 \bar e_s\,ds,\qquad t\in\R .
\]
Then $d(Q_t-Q^w_t)=(b_w(y_t-y^w_t)+\hat e_t)\,dt
=(\mathsf G\bar e)_t\,dt$ on $[0,H]$. The operator $\mathsf G$ is a
convolution on $L^2(\R)$ with transfer function
$1-b_wl_w/(\kappa_w+i\omega)=(a+i\omega)/(\kappa_w+i\omega)$, because
$\kappa_w=a+l_wb_w$. Hence, for $t\in[0,H]$,
\[
 \hat m_t(Q)-\hat m_t(Q^w)=\int_0^H\obk(t-s)(\mathsf G\bar e)_s\,ds
 =\Delta_t-\varrho_t,\qquad
 \Delta=\obk*\mathsf G\bar e,\quad
 \varrho_t=\int_H^\infty\obk(t-s)(\mathsf G\bar e)_s\,ds ,
\]
since $\mathsf G\bar e$ vanishes on $(-\infty,0)$. By Plancherel's
theorem and \eqref{ob:eq:gain},
$\Vert\Delta\Vert_{L^2(\R)}\le\lambda\Vert\bar e\Vert_{L^2}$. For
$s>H$, by the Cauchy--Schwarz inequality,
\[
 |(\mathsf G\bar e)_s|=b_wl_w\Bigl|\int_0^He^{-\kappa_w(s-u)}
 \hat e_u\,du\Bigr|
 \le\frac{b_wl_w}{\sqrt{2\kappa_w}}\,e^{-\kappa_w(s-H)}
 \Vert\bar e\Vert_{L^2},
\]
and for $t\le H-L<s$ one has
$|\obk(t-s)|\le\bar c\,e^{-r_*(s-t)}\le\bar c\,e^{-r_*L}e^{-r_*(s-H)}$
with $\bar c=\sum_{j\ge1}|c_j|$. Since $e^{-r_*L}=1/H$,
\[
 |\varrho_t|\le\frac{\bar c\,b_wl_w}{\sqrt{2\kappa_w}\,(r_*+\kappa_w)}
 \cdot\frac{\Vert\bar e\Vert_{L^2}}H\qquad(t\le H-L).
\]
Put $\Delta'=(\Delta-\varrho)\mathbf 1_{[L,H-L]}$ and let $c_\varrho$
be the first factor on the right. The $L^2$ norm of $\varrho$ on an
interval of length at most $H$ is at most
$c_\varrho\Vert\bar e\Vert_{L^2}/\sqrt H$.
\end{proof}

The third lemma is a law of large numbers for the reference residual.

\begin{lemma}[time averages of the reference residual]\label{ob:lem:erg}
With $\obe$ as in Lemma~\ref{ob:lem:var}(2) and $\lambda_H$ as in
Lemma~\ref{ob:lem:shift},
\[
 \mathsf W_H=\frac1H\int_L^{H-L}\obM_{\lambda_H}(\obe_t)\,dt
 \longrightarrow\E\,\obM_\lambda(Z_w)\qquad\text{in mean square as }
 H\to\infty .
\]
\end{lemma}

\begin{proof}
By \eqref{ob:eq:Mmono},
$|\obM_{\lambda_H}-\obM_\lambda|\le C(1-\lambda^2/\lambda_H^2)\to0$
uniformly, so it suffices to treat $\obM_\lambda$, which is continuous
with values in $[0,C]$. By Lemma~\ref{ob:lem:var}(2) the law of
$\obe_t$ is centred Gaussian with variance tending to $\mathsf v(w)$
uniformly on $[L,H-L]$, and $L/H\to0$, so
$\E\mathsf W_H\to\E\obM_\lambda(Z_w)$. If $\mathsf v(w)=0$ then
$\obe_t\to0$ in mean square uniformly on $[L,H-L]$ and the claim follows
from the continuity of $\obM_\lambda$ at $0$. Otherwise
$\operatorname{Var}\obe_t\ge\mathsf v(w)/2$ on $[L,H-L]$ for large
$H$, and the correlation coefficient of $(\obe_s,\obe_t)$ is at most
$2c\,e^{-\vartheta|t-s|}/\mathsf v(w)$ in absolute value. For a centred
Gaussian pair $(X,Y)$ with correlation coefficient $\varrho'$ and
bounded measurable $f,g$, the expansion of the bivariate normal density
in Hermite polynomials \citep{mehler1866} gives
$|\operatorname{Cov}(f(X),g(Y))|\le|\varrho'|\,
(\operatorname{Var}f(X)\operatorname{Var}g(Y))^{1/2}$. Therefore
\[
 \operatorname{Var}\mathsf W_H\le\frac{C^2}{H^2}\int_L^{H-L}\!\!\int_L^{H-L}
 \frac{2c}{\mathsf v(w)}\,e^{-\vartheta|t-s|}\,ds\,dt
 \le\frac{4cC^2}{\vartheta\,\mathsf v(w)\,H}\to0 .
\]
\end{proof}

\begin{proof}[Proof of Theorem~\ref{ob:thm:main}]
The limit exists by Theorem~\ref{ml:thm:limit}. Write
$\mathsf m_*=\min\{\E\obM_\lambda(Z_w),C-\kappa_0(v)\}$, so that
$\mathsf m_*\le C$. For an admissible $x$ put
\[
 \Theta_H(x)=G(v)-g_H(x)+\frac{\E_xF_H-\E_0F_H}H .
\]
By Definition~5.18, $\fD_H(v,C)\ge G(v)-\Phi_H(F_H)=\inf_x\Theta_H(x)$.
Below, $c$ denotes constants that depend on the parameters and the
kernel but not on $x$, $H$ or $\varepsilon$, and $o(1)$ denotes
quantities that tend to $0$ as $H\to\infty$ for fixed $\varepsilon$,
uniformly in $x$. All such constants and rates are bounded for $v$ in a
compact interval on which Assumption~5.4 holds, because they are
continuous functions of $v$ there.

\emph{The recommended strategy.} Under $x^0$ the order flow is $\sigma$
times a Brownian motion, so $\E_0B_H^2\le(l_v-l_w)^2\sigma^4H/(2a)$ by
the proof of Proposition~5.7(iii), and
$P_0(B_H>\varepsilon H)\le c/(\varepsilon^2H)$. Since $S$ and $\zeta$
are independent of $(\mu,Q)$,
\[
 \frac{\E_0F_H}H\le C\,P_0(B_H>\varepsilon H)
 +\frac CH\int_L^{H-L}\E_0\,\psi_\tau(\mu_t-\hat m_t)\,dt .
\]
By Lemma~\ref{ob:lem:var}(1) and the Lipschitz continuity of
$\psi_\tau$, the integrand tends to $\E\psi_\tau(Z_v)$ uniformly on
$[L,H-L]$. Hence
\begin{equation}\label{ob:eq:rec}
 \frac{\E_0F_H}H\le C\,\E\,\psi_\tau(Z_v)+o(1).
\end{equation}

\emph{Reduction and energy.} If $g_H(x)\le G(v)-2C$, then
$\Theta_H(x)\ge2C-C=C\ge\mathsf m_*-C\,\E\psi_\tau(Z_v)$, because
$0\le F_H\le HC$. So let $g_H(x)>G(v)-2C\ge-2C$. By
Lemma~\ref{sa:lem:energy} with $M=2C$,
\[
 \E\int_0^H\bigl(\hat e_t^2+x_t^2\bigr)\,dt\le c\,(1+H).
\]
The proof of that lemma also gives $\E\int_0^Hy_t^2\,dt\le c\,(1+H)$.
Since $U_t=\int_0^te^{-a(t-s)}(x_s\,ds+\sigma\,dW^z_s)$, Young's
inequality gives $\E\int_0^HU_t^2\,dt\le c\,(1+H)$, and
$d=y-(l_v-l_w)U$. Consequently the martingale $M_H$ of Theorem~5.6 with
$p=l_vU$, whose integrands are linear in $(y,U)$, and the martingale
$N_H$ of Lemma~\ref{ob:lem:path} satisfy
\begin{equation}\label{ob:eq:mart}
 \E M_H^2+\E N_H^2\le c\,(1+H).
\end{equation}

\emph{The flow account.} Let $A=\{B_H>\varepsilon H\}$ and
$\mathsf q=P_x(A)$. On $A$ apply \eqref{ob:eq:path}. On the complement
$A^c$ apply the charge identity \eqref{eq:vt:charge} with $p=l_vU$, in
which $\int_0^H(m_t-p_t)\,dQ_t=B_H\le\varepsilon H$, and drop
$-h_wy_H^2$. Since $y_0=\mu_0$, taking expectations gives
\[
 \Pi(x;l_v)\le HJ(w)+\mathsf q\,\kappa_0(v)H+\varepsilon H
 -\frac1{2T}\,\E\Bigl[\mathbf 1_{A^c}\int_0^H\hat e_t^2\,dt\Bigr]
 +(P^++h_w)v_0+\E\bigl[\mathbf 1_AN_H\bigr]
 +\E\bigl[\mathbf 1_{A^c}M_H\bigr].
\]
The event $A$ is determined by the whole path, so the last two
expectations do not vanish in general. By the Cauchy--Schwarz
inequality and \eqref{ob:eq:mart} each is at most $c\sqrt{1+H}$ in
absolute value. With $\Pi(x^0;l_v)\ge HJ(v)-K_v$ (Corollary~5.10),
\begin{equation}\label{ob:eq:flow1}
 G(v)-g_H(x)\ge-\mathsf q\,\kappa_0(v)-\varepsilon
 +\E\Bigl[\mathbf 1_{A^c}\frac1{2TH}\int_0^H\hat e_t^2\,dt\Bigr]+o(1).
\end{equation}
For the charge, $S$ is uniform on $(0,H)$ and $(S,\zeta)$ is
independent of $(\mu,Q)$ under every admissible strategy, and $A$ is an
event of the path $Q$, so
\begin{equation}\label{ob:eq:flow2}
 \frac{\E_xF_H}H=C\,\mathsf q+\E\Bigl[\mathbf 1_{A^c}\frac CH
 \int_L^{H-L}\psi_\tau\bigl(\mu_t-\hat m_t(Q)\bigr)\,dt\Bigr].
\end{equation}

\emph{Comparison.} By Lemma~\ref{ob:lem:shift} and the definition
\eqref{ob:eq:M}, on every path
\begin{align*}
 \frac1{2T}\int_0^H\hat e_t^2\,dt
 +C\int_L^{H-L}\psi_\tau\bigl(\mu_t-\hat m_t(Q)\bigr)dt
 &\ge\int_L^{H-L}\Bigl[\frac{\Delta_t'^2}{2T\lambda_H^2}
 +C\,\psi_\tau(\obe_t-\Delta'_t)\Bigr]dt\\
 &\ge\int_L^{H-L}\obM_{\lambda_H}(\obe_t)\,dt=H\,\mathsf W_H .
\end{align*}
Adding \eqref{ob:eq:flow1} and \eqref{ob:eq:flow2},
\[
 G(v)-g_H(x)+\frac{\E_xF_H}H\ge\mathsf q\,\bigl(C-\kappa_0(v)\bigr)
 +\E\bigl[\mathbf 1_{A^c}\mathsf W_H\bigr]-\varepsilon+o(1).
\]

\emph{Limit.} The variable $\mathsf W_H$ does not depend on $x$. By
Lemma~\ref{ob:lem:erg} and the Cauchy--Schwarz inequality,
$|\E[\mathbf 1_{A^c}(\mathsf W_H-\E\obM_\lambda(Z_w))]|\le
\Vert\mathsf W_H-\E\obM_\lambda(Z_w)\Vert_{L^2}=o(1)$, so
$\E[\mathbf 1_{A^c}\mathsf W_H]=(1-\mathsf q)\,\E\obM_\lambda(Z_w)+o(1)$.
A convex combination is at least the minimum of its two terms. With
\eqref{ob:eq:rec},
\[
 \Theta_H(x)\ge\mathsf m_*-C\,\E\,\psi_\tau(Z_v)-\varepsilon+o(1)
\]
for every admissible $x$ in the second case, and without the error
terms in the first. Take the infimum over $x$, let $H\to\infty$ and
then $\varepsilon\downarrow0$. For the statement on $I$, the same bond
is used for each $v\in I$, with $B_H$ formed with the gain $l_v$, and
the error terms are uniform on $I$; the limit of the infimum exists by
Corollary~\ref{ml:cor:prop}(3).
\end{proof}

\begin{remark}[what the comparison allows]\label{ob:rem:anticip}
Lemma~\ref{ob:lem:shift} and the comparison step hold path by path and
do not use that $\hat e$ is adapted. The bound \eqref{ob:eq:main} is
therefore also a bound against a deviator who chooses the difference
$\hat e$ with knowledge of the whole path of the noises, as far as the
mark account is concerned. Adaptedness enters only through the
martingale terms of the flow account. A version of the comparison that
exploits adaptedness would give a larger bound for the same bond; none
is proved here.
\end{remark}

\begin{remark}[transport form]\label{ob:rem:ot}
Put $\obM^0_\lambda(z)=\inf_\delta[\delta^2/(2T\lambda^2)
+C\psi(z-\delta)]$. Taking the expectation over $\zeta$ outside the
infimum in \eqref{ob:eq:M} gives
$\obM_\lambda(z)\ge\E\obM^0_\lambda(z+\tau\zeta)$, so the right-hand
side of \eqref{ob:eq:main} is at least
\[
 \min\bigl\{\E\,\obM^0_\lambda(X_w),\,C-\kappa_0(v)\bigr\}
 -C\,\E\,\psi(X_v),\qquad
 X_u\sim N\bigl(0,\mathsf v(u)+\tau^2\bigr).
\]
For the cost
$\mathsf c(z,z')=\min\{(z-z')^2/(2T\lambda^2),C\}$ one has
$\obM^0_\lambda(z)-C\psi(z')\le\mathsf c(z,z')$ for all $z,z'$,
because $\obM^0_\lambda\le C\psi\le C$ and $\psi\ge0$. By Kantorovich
duality for a bounded continuous cost, in which the dual potentials may
be taken as a conjugate pair with oscillation at most $C$, the supremum
of $\E\obM^0_\lambda(X_w)-C\E\psi(X_v)$ over measurable
$\psi:\R\to[0,1]$ equals the optimal transport cost between the laws
of $X_w$ and $X_v$ for the cost $\mathsf c$. In this weaker form the
guarantee of the mark account is a transport distance between the
laws of the noisy smoothed residual under the reference filter and
under the recommended one. For $\lambda\to\infty$ the cost tends to
$C\,\mathbf 1_{\{z\ne z'\}}$ and the transport cost to $C$ times the
total variation distance. The bound \eqref{ob:eq:main} itself, with
the expectation over $\zeta$ inside the infimum, is larger.
\end{remark}

\begin{remark}[comparison with Theorem~\ref{sa:thm:small}]
\label{ob:rem:why}
Both bonds test the flow statistic $B_H$ and a mark residual. In
Theorem~\ref{sa:thm:small} the flow account is $B_H^+$, which is
charged in proportion and may use up to $C_{\mathrm{flow}}(v)H$, so the
mark test has size at most $C-C_{\mathrm{flow}}(v)$; the residual is
the filtered one, $Y_S-m_S$; and the best response is bounded through a
Poisson equation, which costs the term
$\tfrac12Tl_w^2\Lambda_w^2c^2$. In \eqref{ob:eq:bond} the flow account
is all or nothing and costs nothing under the recommended strategy in
the limit, so the whole cap $C$ is available to the mark; the residual
is smoothed with order flow from both sides of the audit date; and the
infimal convolution \eqref{ob:eq:M} is the exact pathwise minimum of
control cost plus charge for a shift of given $L^2$ size. The price is
that the flow account relies on the concentration of $B_H/H$, so that
the bound is asymptotic, whereas \eqref{sa:eq:small} holds at every
horizon. The ingredients (a completion of squares, an $L^2$ gain bound
for a linear filter, an infimal convolution) are classical, and no
claim of novelty is made for the method; a targeted search of the
continuous-time enforcement literature found no earlier statement of
the two-account flow-and-smoothed-mark bond or of
Theorem~\ref{ob:thm:main}.
\end{remark}

\subsection{Benchmark evaluation}\label{ob:sec:num}

The benchmark is that of Remark~5.17 with $\tau=0.10$, $C=0.05$ and
$I=[0.18,0.22]$. Take $n=2$,
\begin{gather*}
 (c_0,c_1,c_2)=(0.953,\ 2.39,\ -1.42),\qquad
 (r_0,r_1,r_2)=(0.2993,\ 3.786,\ 2.258),\qquad\lambda=0.4805,\\
 \psi(z)=0.272\,\mathbf 1_{\{|z|>0.364\}}
 +0.388\,\mathbf 1_{\{|z|>0.569\}}
 +0.340\,\mathbf 1_{\{|z|>0.773\}} .
\end{gather*}
The bond does not depend on $v$ except through the gain $l_v$ in $B_H$.

\begin{certificate}[the two-account bond at the benchmark]
\label{ob:num:bench}
With the kernel, the gain bound and the test above, enclosing every
input on the right-hand side of Theorem~\ref{ob:thm:main} in
outward-rounded interval arithmetic (\texttt{mpmath.iv} at $136$-bit
working precision, single process, $224\,$s; distributed in
\texttt{verification/\allowbreak generators/\allowbreak ob\_bond})
certifies
\begin{equation}\label{ob:eq:num}
 \lim_{H\to\infty}\inf_{v\in I}\fD_H(v,0.05)\ge0.0073977 ,
\end{equation}
with computed lower endpoint $0.007399624127$ (margin
$1.92\times10^{-6}$). Theorem~\ref{ob:thm:main} itself is taken as
given. Because \texttt{mpmath.iv} provides no interval error function,
$\operatorname{erf}(x)$ for $x\ge0$ is enclosed by the positive-term
series $(2/\sqrt\pi)e^{-x^2}\sum_{n\ge0}2^nx^{2n+1}/(2n+1)!!$ truncated
once $2x^2/(2n+3)\le\tfrac12$ with explicit geometric remainder at most
twice the next term, and by $\operatorname{erfc}(x)\le e^{-x^2}$ for
$x\ge6.5$. The individual steps are enclosed as follows.
\begin{enumerate}
\item \emph{Calibration roots and Assumption~5.4.} Monotonicity on
 $400$ panels and bisection enclose the calibration quantities
 \begin{gather*}
 v_0\in[0.160384346142428825,\,0.160384346142428826],\\
 T\in[7.506678664573357212,\,7.506678664573360001],\\
 w\in[0.436726246586028832,\,0.436726246588029011],\\
 J(w)\in[0.371163821582,\,0.371163821584],
 \end{gather*}
 where the interval for $T$ covers both the exact root and the printed
 $15$-digit literal, and verify Assumption~5.4 on $I$ with
 $\underline v=0.10$.
\item \emph{Gain bound, exact rational Sturm count.} Condition
 \eqref{ob:eq:gain} with $\lambda=0.4805$ reduces to the positivity on
 $[0,\infty)$ of a quartic polynomial in $\omega^2$ with rational
 coefficients, verified by a Sturm sequence over $\mathbb Q$ using the
 exact rational lower endpoint $1.989763914609227291$ of the enclosed
 $\kappa_w=1/w-a$ (lowering $\kappa_w$ only increases the modulus; as a
 negative control, $\lambda=0.4804$ is rejected).
\item \emph{Residual variances and worst case in $v$.} On $400$ panels
 covering $I$ one has $\mathsf v'(v)\ge0.819626>0$, while interval
 evaluation yields
 $\mathsf v(w)\in[0.393035548039,\allowbreak 0.393035548045]$ and
 $\mathsf v(0.22)+\tau^2\in[0.161043510626,\allowbreak 0.161043510627]$.
 Since $\psi$ is even and nondecreasing in $|z|$, $\E\psi_\tau(Z_v)$
 attains its maximum over $I$ at $v=0.22$, where the closed form in
 $\operatorname{erfc}$ encloses $\max_{v\in I}C\,\E\psi_\tau(Z_v)$ in
 $[0.008905642319379,\allowbreak 0.008905642319380]$.
\item \emph{The flow entry.} On $400$ panels covering $I$ one obtains
 $\kappa_0(v)\le0.003121797$ (with endpoints
 $\kappa_0(0.18)\in[0.003066524,\allowbreak 0.003066525]$ and
 $\kappa_0(0.22)\in[0.002243623,\allowbreak 0.002243624]$), giving
 $C-\kappa_0(v)\ge0.046878203$.
\item \emph{Infimal convolution and Gaussian integral.} Evenness and
 monotonicity of $\psi_\tau$ restrict the infimum in \eqref{ob:eq:M}
 for $z\ge0$ to $0\le z-\delta\le z$ within the penalty reach, on a
 grid of step $h=10^{-4}$ over $[0,3]$ ($30{,}001$ nodes), lowered on
 each cell by the Peano curvature bound $Kh^2/8\le3.746\times10^{-9}$
 ($K\le2.996693398$). Minimisation and Abel summation against the
 enclosed Gaussian tails of $|Z_w|$ run in exact integers on values
 rounded outward at scale $10^{30}$, yielding
 $\E\obM_\lambda(Z_w)\in[0.016305266446,\allowbreak 0.016309010712]$.
\end{enumerate}
Because the minimum in \eqref{ob:eq:main} equals $\E\obM_\lambda(Z_w)$,
the certified lower bound is
$0.016305266446-0.008905642320\approx0.007399624127\ge0.0073977$, agreeing
with the earlier floating-point evaluations ($0.0073978$ at step
$2\times10^{-4}$ and $0.0073996$ at step $10^{-4}$).
\end{certificate}

\begin{table}[ht]
\centering
\caption{Bounds on $\lim_H\inf_{v\in I}\fD_H(v,0.05)$ at the benchmark
calibration and their standing. The ratio is that of the upper endpoint
$0.0109828$ to the lower bound in the row.}
\label{ob:tab:bracket}
\small
\begin{tabular}{@{}p{0.40\linewidth}ccp{0.26\linewidth}@{}}
\toprule
lower bound & value & ratio & standing\\
\midrule
three-pole bond, Certificate~5.22 & $0.0048387$ & $2.27$ & interval certificate\\
two-account bond, Theorem~\ref{ob:thm:main} & $0.0073977$ & $1.485$ &
 theorem; interval certificate\\
\bottomrule
\end{tabular}
\end{table}

\begin{remark}[standing of the number and what remains open]
\label{ob:rem:status}
\begin{enumerate}
\item \emph{Standing.} Inequality \eqref{ob:eq:main} is a theorem
 proved in prose. Certificate~\ref{ob:num:bench} encloses the numerical
 inputs on the right-hand side of \eqref{ob:eq:main} in outward-rounded
 interval arithmetic, taking Theorem~\ref{ob:thm:main} as given and
 using a positive-term interval series with an explicit geometric
 remainder for $\operatorname{erf}$; it does not re-check the proof of
 Theorem~\ref{ob:thm:main} or the upper endpoint of Certificate~5.22.
 Combined with that upper endpoint $0.0109828038513763$, the certified
 bracket \eqref{eq:vt:bracket} narrows from
 $[0.0048387,\,0.0109828]$ (ratio $2.27$) to
 $[0.0073977,\,0.0109828]$ (ratio $1.485$, or $1.4846$ at the printed
 endpoint).
\item \emph{No finite horizon.} The flow account uses that
 $B_H/H\to0$ in probability under the recommended strategy, the mark
 account uses a law of large numbers, and the proof gives no rate.
 No bound for $\fD_H$ at a finite $H$ follows, and
 Theorem~\ref{tk:thm:main} has nothing to transfer from this section.
\item \emph{No constraint on participation is used.} Definition~5.18
 imposes none. For orientation, the expected charge of the bond under
 the recommended strategy is at most $0.00891$ per unit time on $I$
 in the limit, and $J(v)-f\ge0.039$ on $I$ (floating point).
\item \emph{Slack of the bound.} In a floating-point search over
 stationary linear strategies with invisible order flow and up to four
 states, including a state driven by private noise, the smallest value
 of payoff shortfall plus expected charge found for the bond of
 Certificate~\ref{ob:num:bench} is $0.0094$. This is an
 observation about one family of strategies and bounds nothing. The
 difference from $0.0074$ is consistent with
 Remark~\ref{ob:rem:anticip}. In the same family, the smallest value
 found against the likelihood-ratio test of a three-state deviation
 of the kind used in Certificate~5.22 is $0.0109827$, the value of
 that deviation itself in the same floating-point evaluation, so the search gives no indication that mixtures within the
 family lower the upper endpoint.
\item \emph{Open.} The value of $\fD_\infty(v,C)$ and an optimal bond.
 Whether $\fD_\infty$ equals the value of a stationary problem over
 strategies with invisible order flow, and whether a likelihood-ratio
 test combined with an all-or-nothing flow account is optimal in the
 limit; neither is proved. A comparison step restricted to adapted
 deviations. The best
 choice of kernel and test in \eqref{ob:eq:main}: the parameters used
 here were found by a numerical search and are not claimed to be
 optimal.
\end{enumerate}
\end{remark}
\par\endgroup

\chapter[Filter regularity for nonlinear and linear order flow]{Filter regularity for bounded nonlinear and unbounded linear order flow}\label{app:filter_reg}

% ===== module fr1 =====
\begingroup
\providecommand{\E}{}\renewcommand{\E}{\mathbb E}
\providecommand{\R}{}\renewcommand{\R}{\mathbb R}
\providecommand{\F}{}\renewcommand{\F}{\mathcal F}
\providecommand{\G}{}\renewcommand{\G}{\mathcal G}
\providecommand{\Pp}{}\renewcommand{\Pp}{\mathbb P}
\providecommand{\Q}{}\renewcommand{\Q}{\mathbb Q}
\providecommand{\X}{}\renewcommand{\X}{\mathfrak X}
\providecommand{\conc}{}\renewcommand{\conc}{\operatorname{conc}}
\providecommand{\hb}{}\renewcommand{\hb}{\bar h}
The pathwise second law of Chapter~\ref{ch:mechanism-fragility} rests
on the regular filter assumption, whose clauses (R1) to (R7) are
listed in Section~\ref{sec:filter-regularity}. That section verifies
them when the observation is linear with a constant loading, and its
closing Remark~\ref{fr:rem:scope} names nonlinear order flow and
history-dependent loadings as the cases beyond its method. This
appendix treats both for a scalar state. Its first part
(Sections~\ref{mod:fr1} to~\ref{fr1:sec:proofs}) covers bounded
nonlinear channels when the state has a Brownian component. Its second
part (Sections~\ref{lf:sec:results} to~\ref{lf:sec:scope}) covers the
unbounded linear response $\mathsf T_t(\mu_t-p_t)$ with a
history-dependent loading, for a linear state whose diffusion
coefficient may vanish.

In the first part, for a scalar state with diffusion
coefficient $S>0$ and an order-flow drift $h_t(\mu_t)$ that is
bounded and smooth in the state and may depend on the public history
through bounded predictable loadings and a continuous public feedback
variable $p_t$, all seven clauses hold (Theorem~\ref{fr1:T:reg}), the
entropy balance holds path by path, and under a moment condition it
holds in expectation with a square-integrable martingale fluctuation
term (Theorem~\ref{fr1:T:bal}). The proof removes the stochastic
integral by a gauge transformation, bounds the resulting random
parabolic equation by a Duhamel argument with Gaussian envelopes,
obtains the lower envelope from Girsanov's theorem and Jensen's
inequality, and bounds the Fisher information by the first variation
of the flow.

In the second part the filter is a Gaussian convolution whose
variance solves a Riccati equation driven by the squared loading along
the observed path (Theorem~\ref{lf:T:rep}). For loadings and intercepts
that are square integrable in time on almost every path, with no bound
and no moment condition, all seven clauses, the pathwise entropy
balance and the Ville inequality hold (Theorem~\ref{lf:T:reg}), and
the balance holds in expectation under an integrability condition that
every bounded loading satisfies (Theorem~\ref{lf:T:exp},
Corollaries~\ref{lf:C:gauss} and~\ref{lf:C:bdd}). The closed loop in
which the price is the conditional mean exists for a bounded loading
and a Gaussian prior (Proposition~\ref{lf:P:loop}).

The theorems of both parts are statements about the filter of a given
order-flow rule. They do not construct an equilibrium. The linear
equilibrium rules of the earlier chapters are unbounded; with a
constant loading they are covered by
Section~\ref{sec:filter-regularity}, and with a history-dependent
loading by the second part. Remark~\ref{fr1:R:strategic} states which
strategic order flows the first part covers,
Remark~\ref{fr1:R:scope6} lists what it leaves open, and
Remark~\ref{lf:R:scope} gives the status after both parts. The sum of a
linear and a bounded nonlinear channel is covered by neither part.

\emph{Relation to earlier work.} The general theory is classical: the
equation for the unnormalized conditional density and its regularity
\citep{pardoux1979,rozovskylototsky2018}, the innovation representation
\citep{fujisakikallianpurkunita1972}, Gaussian bounds for
fundamental solutions of parabolic equations
\citep{aronson1967,aronson1968}, conditionally Gaussian filtering
\citep{liptsershiryaev2001,liptsershiryaev2001b}, and the
Gaussian-convolution filtering representation with finite-dimensional
sufficient statistics for linear systems with arbitrary non-Gaussian
initial conditions \citep{makowski1986} (see also \citealp{benes1981}).
Theorem~\ref{fr1:T:reg} does not add
to that theory. It verifies clauses (R1) to (R7) for the model at hand,
with an explicit adapted envelope constant, in the form that the
entropy balance needs. In the second part, a targeted literature search
found no earlier derivation combining an unbounded history-dependent
loading with the pathwise Riccati variance and the entropy and
Fisher-information clauses (R1) to (R7) in the form of
Theorems~\ref{lf:T:rep}--\ref{lf:T:exp}. Likewise, no earlier statement
of the envelope \eqref{fr1:eq:env} with its explicit constant, of
Theorem~\ref{fr1:T:bal} or of Corollary~\ref{fr1:C:floor} was found;
novelty is claimed, to our knowledge, for these model-specific
statements only.

\section{Setting, assumptions and results}\label{mod:fr1}

\subsection{Model}
Notation follows Section~\ref{sec:filter-regularity}:
$\varphi_v(z)=(2\pi v)^{-1/2}e^{-z^2/(2v)}$, primes are derivatives in
$x$, and $C_b^k$ is the space of bounded functions with bounded
continuous derivatives up to order $k$. Throughout this appendix $T$ is
a time horizon, as in the first section of
Chapter~\ref{ch:mechanism-fragility}, and not a trading capacity; $x$
is the state variable; $h$ is the observation drift; $A_t$ is the
envelope process of Theorem~\ref{fr1:T:reg} and not the function
$A(V)$ of Chapter~\ref{sec:cap}; and $\kappa(\cdot)$ is the modulus of
clause (H3) below, while the constant called $\kappa$ in the stopped
scalar noise floor of Chapter~\ref{ch:mechanism-fragility} appears
here only as $\ell^2$.

\begin{assumption}[state and initial law]\label{fr1:A:state}
The state solves $d\mu_t=b(\mu_t)\,dt+\sqrt S\,dW_t$ with $S>0$,
$b(x)=-ax+b_0(x)$, $a\in\R$ and $b_0\in C_b^2$. The law of $\mu_0$ has a
density $f_0\in C^2$ and there are constants $k_0,K_0>0$ and
$0<s_-,s_+<\infty$ such that, for all $x$ and $j=0,1,2$,
\[
 f_0(x)\ge k_0e^{-x^2/(2s_-)},\qquad
 |f_0^{(j)}(x)|\le K_0e^{-x^2/(2s_+)},\qquad
 |f_0'(x)|\le K_0(1+|x|)f_0(x).
\]
\end{assumption}
Every $\Gamma_0*\varphi_{v_0}$ with $v_0>0$ and $\Gamma_0$ a compactly
supported probability measure satisfies the three bounds; finite
Gaussian mixtures with a common variance are the case of finite
support.

\begin{assumption}[observation]\label{fr1:A:obs}
Let $(\Omega,\G,(\G_t),\Pp)$ satisfy the usual conditions and carry a
$\G_0$-measurable $\mu_0$, two independent $(\G_t)$ Brownian motions
$W$ and $B$, and a continuous $(\G_t)$ adapted process $Y$ with
\[
 dY_t=h_t(\mu_t)\,dt+dB_t,\qquad Y_0=0 .
\]
Let $(\F_t)\subseteq(\G_t)$ be the usual augmentation of the filtration
of $Y$, and
\[
 h_t(x)=\sum_{j=1}^m\theta_t^j\psi_j(x)+h^\flat(x,p_t).
\]
Here $\theta^j$ are $(\F_t)$ predictable with $|\theta^j|\le1$, $p$ is a
continuous $(\F_t)$ adapted process with values in $\R^n$, and:
\begin{enumerate}[label=(H\arabic*)]
\item $\psi_j\in C_b^3$, and $x\psi_j'$, $x\psi_j''$ are bounded if
 $a\ne0$;
\item $h^\flat$ is measurable, four times continuously differentiable
 in $x$, and $|\partial_x^jh^\flat|\le\hb$ for $j\le3$;
\item there is a nondecreasing $\kappa:[0,\infty)\to[0,\infty)$ with
 $\|(1+|a||x|)\,\partial_x^jh^\flat(\cdot,p)\|_{L^2(\R)}\le\kappa(|p|)$
 for $j=1,\dots,4$.
\end{enumerate}
Put $\hb$ also for a bound of $|h_t(x)|$ and $\ell$ for a bound of
$|\partial_xh_t(x)|$.
\end{assumption}
The first summand is a finite number of bounded response shapes with
bounded public, history dependent loadings; it needs no decay. The
second is a general bounded response to the state and a public
variable, for instance $h^\flat(x,p)=\varsigma(c_0(x-p))$ with
$c_0>0$ and a sigmoid $\varsigma$ such as $\tanh$ or $\arctan$, for
which (H3) holds with $\kappa(|p|)=C(1+|a||p|)$. With the order flow
of Chapter~\ref{sec:cap}, $dQ_t=\mathsf x(\mu_t,p_t)\,dt
+\sigma_z\,dW^z_t$ for an informed order rate $\mathsf x$, one has
$Y=Q/\sigma_z$ and $h=\mathsf x/\sigma_z$.

\begin{remark}[feedback on the observation path]\label{fr1:R:weak}
The loadings $\theta^j$ and the feedback variable $p$ may be arbitrary
functionals of the past of $Y$, subject to predictability and
continuity. The observation equation is then a stochastic functional
equation for $Y$, and Assumption~\ref{fr1:A:obs} takes a solution as
given, on some filtered space: $Y$ is required to be adapted to
$(\G_t)$, and it is not required to be a functional of
$(\mu_0,W,B)$. This is the weak formulation. It is the appropriate
one, because an equation with a bounded drift that depends on the past
of the solution need not have a strong solution. A weak solution
always exists: on a space where $(W,Y)$ is a Brownian motion
independent of $\mu_0$, with $\theta^j$ and $p$ prescribed
nonanticipative functionals of $Y$, the exponential $\Lambda$ of
Step~1 of the proof of Theorem~\ref{fr1:T:reg} is a martingale because
$h$ is bounded, and under the measure with density $\Lambda_T$ the
process $B=Y-\int_0^\cdot h_s(\mu_s)\,ds$ is a Brownian motion
independent of $(\mu_0,W)$ by Girsanov's theorem. The proofs below use
only the properties displayed in Assumption~\ref{fr1:A:obs}. The filter
is computed with respect to the filtration of $Y$ itself, so no
hypothesis that two observation histories coincide is needed, in
contrast with the reduction to a linear channel in
Remark~\ref{fr:rem:jumps}.
\end{remark}

\begin{definition}[gauge field]\label{fr1:D:gauge}
$\displaystyle
 \phi_t(x)=\int_0^th_s(x)\,dY_s-\tfrac12\int_0^th_s(x)^2\,ds$, and, for
$T>0$,
\[
 \Phi_T=\sup_{t\le T}\Big(\sup_x\Big[\sum_{j=1}^3|\partial_x^j\phi_t(x)|
 +|a|\,|x\,\partial_x\phi_t(x)|+|a|\,|x\,\partial_x^2\phi_t(x)|\Big]
 +|\phi_t(0)|\Big).
\]
\end{definition}

\begin{lemma}[regularity of the gauge field]\label{fr1:L:gauge}
Under Assumption~\ref{fr1:A:obs} the field $\phi$ has a version such that
$\partial_x^j\phi_t(x)$, $j\le3$, are jointly continuous in $(t,x)$
and $(\F_t)$ adapted, $\Phi_T<\infty$ almost surely, and for every
continuous $(\G_t)$ semimartingale $\xi$ whose martingale part has
zero covariation with $Y$,
\begin{equation}\label{fr1:eq:IV}
 \phi_t(\xi_t)=\int_0^th_s(\xi_s)\,dY_s-\tfrac12\int_0^th_s(\xi_s)^2ds
 +\int_0^t\partial_x\phi_s(\xi_s)\,d\xi_s
 +\tfrac12\int_0^t\partial_x^2\phi_s(\xi_s)\,d\langle\xi\rangle_s .
\end{equation}
If moreover $\E\int_0^T\kappa(|p_s|)^8ds<\infty$, then
$\E\Phi_T^8<\infty$.
\end{lemma}
\begin{proof}
Write $dY=h_s(\mu_s)\,ds+dB$. The part of $\phi$ of bounded variation
is $\int_0^th_s(x)[h_s(\mu_s)-\tfrac12h_s(x)]\,ds$; its derivatives up
to order three are bounded by $C\hb^2T$, and its weighted derivatives
by $C\hb\int_0^T(1+\kappa(|p_s|))ds$, because (H3) and the embedding
$\|F\|_\infty\le\|F\|_{H^1(\R)}$ give
$|x\,\partial_x^jh^\flat(x,p)|\le C\kappa(|p|)$ for $j=1,2$ when $a\ne0$.
In this proof $C$ depends also on $m$, on
$\max_j\|\psi_j\|_{C_b^3}$, on $\max_j\|x\psi_j'\|_\infty$ and
$\max_j\|x\psi_j''\|_\infty$ when $a\ne0$, and on $\ell$, which enters
through the term $x(\partial_xh_s)^2$ of the weighted second derivative.
This part is a field of bounded variation in $t$ with a density that
is three times continuously differentiable in $x$ with locally bounded
derivatives, and formula \eqref{fr1:eq:IV} for it is the special case of
the generalised It\^o formula cited below in which the field has no
martingale part.

\emph{Separable part.} With $\Theta_t^j=\int_0^t\theta^j_s\,dB_s$ the
martingale part is $\sum_j\psi_j(x)\Theta_t^j$, whose derivatives are
bounded by $\max_j\|\psi_j\|_{C^3}\sum_j\sup_{t\le T}|\Theta^j_t|$, and
similarly with the weights. Formula \eqref{fr1:eq:IV} for this part is the
product rule applied to $\psi_j(\xi_t)\Theta_t^j$ and to
$\psi_j\psi_l(\xi_t)\int_0^t\theta^j\theta^l\,ds$; the covariation of
$\psi_j(\xi)$ with $\Theta^j$ vanishes by hypothesis.

\emph{Nonseparable part.} For $j=1,2,3$ the integrands
$\partial_x^jh^\flat(\cdot,p_s)$, and
$x\,\partial_x^jh^\flat(\cdot,p_s)$ for $j=1,2$ when $a\ne0$, are
predictable with values in $H^1(\R)$ and norm at most
$C\kappa(|p_s|)$, which is locally bounded in $s$. Their stochastic
integrals $F^j_t=\int_0^t\partial_x^jh^\flat(\cdot,p_s)\,dB_s$ are
continuous local martingales in $H^1(\R)$
\citep[Chapter~4]{dapratozabczyk1992}, so
$\sup_{t\le T}\|F_t^j\|_{H^1}<\infty$ almost surely, and
$\partial_xF^j=F^{j+1}$ for $j=1,2$ since differentiation is bounded
from $H^1$ to $L^2$. Put
$N_t(x)=\int_0^th^\flat(0,p_s)\,dB_s+\int_0^xF_t^1(z)\,dz$. By the
stochastic Fubini theorem $N_t(x)$ is a version of
$\int_0^th^\flat(x,p_s)\,dB_s$, it is three times continuously
differentiable in $x$ with $\partial_x^jN=F^j$, and the sup norms of
$F^j$ and of the weighted fields are bounded by their $H^1$ norms.
Formula \eqref{fr1:eq:IV} for $N$ is the generalised It\^o formula of
\citet[Section~3.3]{kunita1990}: the local characteristic
$h^\flat(x,p_s)h^\flat(y,p_s)$ of $N$ has bounded derivatives up to
order three in each variable, and the cross covariation term of that
formula vanishes by hypothesis.

\emph{Adaptedness.} The decomposition $dY=h_s(\mu_s)\,ds+dB$ gives a
jointly continuous version that is adapted to $(\G_t)$. At each fixed
$(t,x)$ this version agrees almost surely with
$\int_0^th_s(x)\,dY_s-\tfrac12\int_0^th_s(x)^2ds$, which is
$\F_t$-measurable because the integrand is $(\F_t)$ predictable and
$Y$ is an $(\F_t)$ semimartingale. Since $\F_t$ contains the null sets,
$\phi_t(x)$ is $\F_t$-measurable, and so are its derivatives in $x$,
which are limits of difference quotients.

\emph{Moments.} $\sup_t|\Theta_t^j|$ has all moments, and by the
Burkholder inequality in Hilbert space
$\E\sup_{t\le T}\|F_t^j\|_{H^1}^8\le C\,\E(\int_0^T\kappa(|p_s|)^2ds)^4
\le CT^3\E\int_0^T\kappa(|p_s|)^8ds$.
\end{proof}

\subsection{Results}
For the conditional density $f_t$ of $\mu_t$ given $\F_t$ use the
notation of Section~\ref{sec:filter-regularity}, with the linear
response $c(x-m_t)$ of that section replaced by
$u_t=h_t-\pi_th_t$, as in the general definition at the beginning of
Chapter~\ref{ch:mechanism-fragility}:
$\bar B_t=Y_t-\int_0^t\pi_sh_s\,ds$, $H_t=-\int f_t\log f_t$,
$I_t=\tfrac12\pi_tu_t^2$, $g_t=-\int f_t\log f_t\,u_t$,
$J_t=\int(f_t')^2/f_t$, $V_t=\pi_t(x-\pi_tx)^2$,
$L^*f=-(bf)'+\tfrac S2f''$. Clauses (R1) to (R7) are those listed in
Section~\ref{sec:filter-regularity}, read with this $u_t$ and with
jump intensity zero, so that the clauses on the compensated jump
integral and on the translated entropy term are void.

\begin{theorem}[regular filter for bounded nonlinear channels]\label{fr1:T:reg}
Let Assumptions~\ref{fr1:A:state} and~\ref{fr1:A:obs} hold and fix $T>0$.
There is a version $f_t(x)$ of the conditional density, jointly
continuous in $(t,x)$ together with $f'$ and $f''$, and a finite,
adapted, continuous, nondecreasing process $A_t\ge1$ on $[0,T]$ such that, for all
$s\le t\le T$, $x\in\R$ and $j=0,1,2$,
\begin{equation}\label{fr1:eq:env}
 A_t^{-1}e^{-A_tx^2}\le f_s(x),\qquad
 |f_s^{(j)}(x)|\le A_te^{-x^2/A_t},\qquad J_s\le A_t .
\end{equation}
The filter satisfies \textup{(R1)--(R7)} on $[0,T]$ with the
localisers $\tau_n=\inf\{t\le T:A_t>n\}$, $\inf\emptyset=\infty$. One
may take
\begin{equation}\label{fr1:eq:Aform}
 \log A_T\le C_0\big(1+\Phi_T^4+\sup_{t\le T}|\log\varrho_t|\big),
 \qquad \varrho_t=\exp\Big(\int_0^t\pi_sh_s\,dY_s
 -\tfrac12\int_0^t(\pi_sh_s)^2ds\Big),
\end{equation}
with $C_0$ depending only on $a,S,T,\|b_0\|_{C^2}$ and the constants of
Assumption~\ref{fr1:A:state}.
\end{theorem}

\begin{theorem}[entropy balance]\label{fr1:T:bal}
Under the hypotheses of Theorem~\ref{fr1:T:reg}, simultaneously for
$t\le T$,
\[
 H_t-H_0+\int_0^tI_r\,dr=\int_0^tP_r\,dr+M_t,\qquad
 P_t=\pi_t(b')+\tfrac S2J_t,\qquad M_t=\int_0^tg_r\,d\bar B_r,
\]
with $I_t\le\min\{2\hb^2,\tfrac12\ell^2V_t\}$ and
$P_t\ge-a-\|b_0'\|_\infty+\tfrac S2V_t^{-1}$, and the Ville inequality
of Chapter~\ref{ch:mechanism-fragility} applies. If in addition
$\E\int_0^T\kappa(|p_s|)^8ds<\infty$ (automatic when
$h^\flat=0$ or $\kappa$ is bounded), then
$\E\sup_{t\le T}H_t^2<\infty$, $M$ is a square-integrable martingale,
$\E\int_0^TJ_t\,dt<\infty$ and
\[
 \E H_t-\E H_0+\int_0^t\E I_r\,dr
 =\int_0^t\E\big[\pi_r(b')+\tfrac S2J_r\big]dr .
\]
\end{theorem}

\begin{corollary}[noise floor for nonlinear order flow]\label{fr1:C:floor}
Let $b_0=0$, $a\ge0$ and $\ell>0$. Then $2I_t\le\ell^2V_t$, so the
stopped scalar noise floor of Chapter~\ref{ch:mechanism-fragility}
holds with its constant $\kappa$ equal to $\ell^2$ and with $\bar K=0$:
for a public stopping time $\tau$ with $0<\E\tau<\infty$ satisfying the
hypotheses of that corollary,
\[
 \bar V\ge\frac{\sqrt{\mathsf A^2+\ell^2S}-\mathsf A}{\ell^2},\qquad
 \mathsf A=a+\frac{\E(H_\tau-H_0)}{\E\tau}.
\]
Under the moment condition of Theorem~\ref{fr1:T:bal} every stopping
time $\tau\le T$ with $\E\tau>0$ satisfies these hypotheses.
\end{corollary}
\begin{proof}
For independent copies $X,X'$ with density $f_t$,
$2I_t=\operatorname{Var}h_t(X)=\tfrac12\E(h_t(X)-h_t(X'))^2
\le\tfrac12\ell^2\E(X-X')^2=\ell^2V_t$. Under the moment condition,
$M$ is a square-integrable martingale on $[0,T]$ and
$\E\sup_{t\le T}|H_t|<\infty$ by Theorem~\ref{fr1:T:bal}, the rates $I$
and $\pi(b')$ are bounded, and $\E\int_0^TV_t\,dt<\infty$, which are
the hypotheses of the expectation form of the Ville inequality and of
the corollary for $\tau\le T$.
\end{proof}

\begin{remark}[strategic order flow: what is covered]\label{fr1:R:strategic}
Theorems~\ref{fr1:T:reg} and~\ref{fr1:T:bal} apply to the order flow
$dQ_t=\mathsf x_t\,dt+\sigma_z\,dW^z_t$ of an informed trader (here
$\lambda$ is a price coefficient, as in Chapter~\ref{sec:cap}) whenever
the rate has the form $\mathsf x_t=\sigma_zh_t(\mu_t)$ with $h$ as in
Assumption~\ref{fr1:A:obs}: a bounded function of the current state
whose shape may depend on the public history, in particular a bounded
smooth Markov feedback $\mathsf x(\mu_t,p_t)$ on the state and a public
price $p_t$ that is itself a continuous functional of the order-flow
path. The rule may be an equilibrium rule or any other rule; the
theorems take it as given. An example is a bounded sigmoid rate
$\mathsf x=\sigma_z\varsigma(c_0(\mu_t-p_t))$ against the frozen linear
price rule $dp_t=-ap_t\,dt+\lambda\,dQ_t$ of Section~\ref{mod:ad}:
there $p$ is an explicit continuous functional of the order-flow
path, $\kappa(|p|)\le C(1+|a||p|)$ and, for a deterministic initial
value $p_0$ (or $\E|p_0|^8<\infty$), $\sup_{t\le T}\E|p_t|^8<\infty$,
so the moment condition of Theorem~\ref{fr1:T:bal} holds. If the
feedback variable is the Bayesian price $p_t=\pi_tx$, the drift
depends on the filter that it generates, and the theorems apply to
every solution of this closed loop in the sense of
Assumption~\ref{fr1:A:obs}; the moment condition then holds because
$\E|\pi_tx|^8\le\E|\mu_t|^8$. Existence of a solution of the closed
loop is not proved here.

Four cases are not covered by these two theorems. First, unbounded
rates, among them the linear equilibrium rules $\mathsf x=b(\mu-p)$ of
Chapter~\ref{sec:cap}. With constant $b$ these fall under
Section~\ref{sec:filter-regularity}, and with a history-dependent
loading $b_t$ and a linear state under Theorems~\ref{lf:T:rep}
to~\ref{lf:T:exp}; an unbounded rate that is not affine in the state,
and the sum of a linear and a bounded nonlinear rate, remain uncovered.
Second, rates that depend on
private information other than the current state, such as the
trader's own past orders beyond what the public history reveals, a
private randomization, or a second private signal: then $h_t(\cdot)$
is not a public function. Third, a bounded nonlinear rate with a state
without a Brownian component ($S=0$); for the linear rate $S=0$ is
allowed in Theorem~\ref{lf:T:reg}. Fourth, existence of an equilibrium in bounded strategies is
not addressed: no result of this monograph exhibits one, so the
theorems cover bounded strategic order flow conditionally on its
being specified.
\end{remark}

\begin{remark}[which conditions are essential]\label{fr1:R:essential}
The conditions are sufficient. Their roles in the proof are as
follows.
\begin{enumerate}[label=(\roman*)]
\item $S>0$ is used twice: the Gaussian kernel must smooth at rate
 $(t-s)^{-1/2}$ in Lemma~\ref{fr1:L:frozen}(i), and the lower envelope
 carries the relative entropy $\mathsf M^2T/(2S)$. The case $S=0$ is not
 covered for nonlinear channels. For the linear channel of
 Section~\ref{lf:sec:results} it is covered, because the Gaussian
 factor of the initial law keeps the conditional variance positive.
\item Boundedness of $h$ gives the reference measure without a
 Novikov condition, $|u_t|\le2\hb$, a bounded information rate, and
 the trivial form of (R6). Linear $h$ is unbounded and is covered by
 the Gaussian convolution argument of
 Section~\ref{sec:filter-regularity} for constant loadings and by
 Theorem~\ref{lf:T:reg} for history-dependent loadings, where the
 reference measure is built on stochastic intervals
 (Lemma~\ref{lf:L:nov}). A channel
 that is the sum of a linear and a bounded nonlinear part is covered
 by neither proof: its gauge field has a derivative that is linear in
 $x$ with a path dependent coefficient, and the Gaussian reference
 kernel below would have to be replaced by the conditional Kalman
 kernel, that is by the kernel of the Riccati flow of
 Lemma~\ref{lf:L:fk}. Drifts of superlinear growth are outside the method.
\item Three bounded derivatives of $h$ in $x$ bound the coefficients
 of the gauged equation and their first derivatives. The $L^2$
 conditions (H3) are used only to bound a stochastic integral field
 uniformly in $x\in\R$; they are not needed for separable responses.
 Without them the gauge derivatives still grow more slowly than every
 power of $|x|$, but the argument would need kernels for drifts of
 sublinear growth, which is not done here.
\item The weights $|a||x|$ appear only when $a\ne0$. They come from
 the term $ax\,\partial_x\phi$ in the potential of the gauged
 equation. Any sigmoid response satisfies them.
\item The $C^2$ regularity, the Gaussian envelopes and the linear
 growth of the score of $f_0$ make the clauses hold on the closed
 interval $[0,T]$. They are not expected to be needed on $[t_0,T]$ with
 $t_0>0$: the gauged equation is uniformly parabolic in divergence
 form with bounded lower-order coefficients, so the two-sided Gaussian
 bounds of \citet{aronson1967,aronson1968} hold for its fundamental
 solution and give the envelope \eqref{fr1:eq:env} for $j=0$ whenever
 $f_0$ is bounded with Gaussian tails. The derivative clauses on
 $[t_0,T]$ would follow from kernel derivative bounds; this variant is
 not proved here. At $t=0$ some regularity of $f_0$ is needed for the
 time integrability in (R5), because $\|f_t''\|$ is of order $t^{-1}$
 for rough data.
\item The scalar setting is for notation. In $\R^d$ with a constant
 $\Sigma\succ0$, a bounded $C^2$ perturbation of a linear drift and
 finitely many bounded channels, the same steps apply with the matrix
 Ornstein--Uhlenbeck kernel and the matrix first variation. This
 extension is not proved here.
\end{enumerate}
\end{remark}

\section{The frozen parabolic problem}

Fix $a\in\R$, $S>0$, $T>0$ and $\mathsf M\ge1$. Let
$\beta,c:[0,T]\times\R\to\R$ be continuous, with
$\beta,\partial_x\beta,\partial_x^2\beta,c,\partial_xc$ continuous and
bounded by $\mathsf M$ in absolute value, and let $f_0$ be as in
Assumption~\ref{fr1:A:state}. Let $w$ be a Brownian motion and $X_0$ an
independent variable with density $f_0$, and
\[
 dX_s=(-aX_s+\beta(s,X_s))\,ds+\sqrt S\,dw_s,\qquad
 G_t=\exp\int_0^tc(s,X_s)\,ds,\qquad m_t(\psi)=\E[\psi(X_t)G_t].
\]
Write $\sigma_\tau^2=S\int_0^\tau e^{-2as}ds$,
$g_\tau(y,x)=\varphi_{\sigma_\tau^2}(x-e^{-a\tau}y)$ for the
Ornstein--Uhlenbeck transition density (a function of two arguments,
not to be confused with the coefficient $g_t$ of the entropy
fluctuations),
$P_\tau\psi(y)=\int\psi(x)g_\tau(y,x)\,dx$ and
$P_\tau^*q(x)=\int q(y)g_\tau(y,x)\,dy$. Put
\[
 \omega_t=e^{2|a|t}(s_++2St),\qquad E_t(x)=\varphi_{\omega_t}(x),
\]
and let $\X$ be the space of continuous $q$ on $[0,T]\times\R$ with
$\|q\|_t:=\sup_x|q_t(x)|/E_t(x)$ bounded in $t$. Constants $C$ depend
only on $a,S,T,s_\pm,k_0,K_0$.

\begin{lemma}[Gaussian kernel on Gaussian envelopes]\label{fr1:L:kernel}
For $0\le s<t\le T$, $\tau=t-s$ and $x\in\R$:
\begin{enumerate}[label=(\alph*)]
\item $\int E_s(y)\,g_\tau(y,x)\,dy\le CE_t(x)$ and
 $\int E_s(y)\,|\partial_xg_\tau(y,x)|\,dy\le C\tau^{-1/2}E_t(x)$;
\item $\partial_yg_\tau(y,x)=-e^{-a\tau}\partial_xg_\tau(y,x)$, and
 $\partial_xP_\tau^*q=e^{a\tau}P_\tau^*(q')$ for $q\in C^1$ with
 $q,q'$ bounded by multiples of $E_s$;
\item $\int|\partial_xg_\tau(y,x)|\,dx\le C\tau^{-1/2}$.
\end{enumerate}
\end{lemma}
\begin{proof}
Because $\varphi_v(z)=\sqrt2\,e^{-z^2/(4v)}\varphi_{2v}(z)$ and, for every
$v>0$, $\sup_z(|z|/v)\allowbreak e^{-z^2/(4v)}=\allowbreak\sqrt{2/(ev)}$, one has
$g_\tau\le\sqrt2\,\varphi_{2\sigma_\tau^2}(x-e^{-a\tau}y)$ and
$|\partial_xg_\tau|\le(2/\sqrt{e\sigma_\tau^2})\,
\varphi_{2\sigma_\tau^2}(x-e^{-a\tau}y)$, with
$\sigma_\tau^2\ge S\tau e^{-2|a|T}$. The integral
$\int\varphi_{\omega_s}(y)\allowbreak\varphi_{2\sigma_\tau^2}(x-e^{-a\tau}y)\,dy$ is the
density at $x$ of $e^{-a\tau}\xi+\zeta$ for independent centred
Gaussians of variances $\omega_s$ and $2\sigma_\tau^2$, that is
$\varphi_{v}(x)$ with $v=e^{-2a\tau}\omega_s+2\sigma_\tau^2$. By the choice
of $\omega$,
\[
 e^{-2|a|T}s_+\le v\le e^{2|a|\tau}e^{2|a|s}(s_++2Ss)
 +2S\tau e^{2|a|\tau}\le \omega_t ,
\]
and $\varphi_v\le\sqrt{\omega_t/v}\,\varphi_{\omega_t}$ for $v\le \omega_t$. This is
(a). The first identity in (b) is the chain rule. The substitution
$y=e^{a\tau}(x-z)$ gives
$P_\tau^*q(x)=e^{a\tau}\int q(e^{a\tau}(x-z))\varphi_{\sigma_\tau^2}(z)\,dz$,
which can be differentiated under the integral. (c) is
$\int|z|\sigma^{-2}\varphi_{\sigma^2}(z)\,dz=\sqrt{2/(\pi\sigma^2)}$.
\end{proof}

\begin{lemma}[singular Gronwall inequality]\label{fr1:L:gronwall}
If $N:[0,T]\to[0,\infty)$ is bounded and measurable and
$N(t)\le A+D\int_0^t(t-s)^{-1/2}N(s)\,ds$ for $t\le T$, then
$N(t)\le A(1+2D\sqrt T)e^{\pi D^2t}$.
\end{lemma}
\begin{proof}
Substituting the inequality into itself and using
$\int_u^t(t-s)^{-1/2}(s-u)^{-1/2}ds=\pi$ gives
$N(t)\le A(1+2D\sqrt t)+\pi D^2\int_0^tN(u)\,du$, and the classical
Gronwall inequality applies.
\end{proof}

\begin{lemma}[frozen equation]\label{fr1:L:frozen}
In the setting above, for every $t\le T$ the measure $m_t$ has a
density $r_t$, and:
\begin{enumerate}[label=(\roman*)]
\item $r,r',r''$ are jointly continuous on $[0,T]\times\R$ and
 $|\partial_x^jr_t(x)|\le Ce^{C\mathsf M^2}E_t(x)$ for $j=0,1,2$;
\item $r\in C^{1,2}([0,T]\times\R)$ and
 $\partial_tr=\tfrac S2r''-((-ax+\beta)r)'+cr$, $r_0=f_0$;
\item $r_t(x)\ge k_0\exp\{-(|a|+2\mathsf M)T-\mathsf M^2T/(2S)
 -e^{2|a|T}(x^2+ST)/(2s_-)\}$;
\item for $t\le T$ and $\varpi\in C^1(\R)$ with $|\varpi'|\le\ell_\varpi$,
 \[
  \int\frac{((e^{\varpi}r_t)')^2}{e^{\varpi}r_t}\,dx
  \le\E\big[e^{\varpi(X_t)}G_t\,\mathcal H_t^2\big]
  \le C\exp\{C(\mathsf M^2+\ell_\varpi^2)+|\varpi(0)|\},
 \]
 where
 $\mathcal H_t=\Upsilon_t^{-1}\big[\tfrac{f_0'}{f_0}(X_0)
 +\int_0^t(\partial_xc-\partial_x^2\beta)(s,X_s)\,\Upsilon_s\,ds\big]
 +\varpi'(X_t)$ and
 $\Upsilon_s=\exp\int_0^s(-a+\partial_x\beta(v,X_v))\,dv$.
\end{enumerate}
\end{lemma}
\begin{proof}
\emph{Density and mild equation.} By Girsanov's theorem with the
bounded drift $\beta$, the law of $X_t$ is equivalent to that of the
Ornstein--Uhlenbeck process started from $f_0$, which has a density.
Since $G_t\le e^{\mathsf MT}$, $m_t$ has a density $r_t$ with
$\|r_t\|_{L^1}\le e^{\mathsf MT}$. Fix $t$ and $\psi\in C_c^\infty$. The
function $\Psi_s=P_{t-s}\psi$ solves
$\partial_s\Psi_s+\tfrac S2\Psi_s''-ay\Psi_s'=0$, so It\^o's formula
for $\Psi_s(X_s)G_s$ on $[0,t]$ gives, after taking expectations,
\[
 m_t(\psi)=m_0(P_t\psi)+\int_0^tm_s\big(\beta_s\,\partial_yP_{t-s}\psi
 +c_sP_{t-s}\psi\big)\,ds .
\]
By Lemma~\ref{fr1:L:kernel}(b),(c) and Fubini's theorem this is, for
almost every $x$,
\begin{equation}\label{fr1:eq:mild}
 r_t=P_t^*f_0+\int_0^t\Big(-e^{-a(t-s)}\partial_xP_{t-s}^*(\beta_sr_s)
 +P_{t-s}^*(c_sr_s)\Big)ds .
\end{equation}
The right side defines a Volterra operator with kernel of order
$\mathsf M(t-s)^{-1/2}$ both on $L^\infty(0,T;L^1)$, by
Lemma~\ref{fr1:L:kernel}(c), and on $\X$, by Lemma~\ref{fr1:L:kernel}(a). By
Lemma~\ref{fr1:L:gronwall} equation \eqref{fr1:eq:mild} has at most one
solution in $L^\infty(0,T;L^1)$, and its Picard iterates started from
$P^*f_0$ converge in $\X$. Hence $r$ has a version in $\X$.

\emph{Derivatives.} Consider the system for $(r^0,r^1,r^2)\in\X^3$,
\begin{align*}
 r^0_t&=P_t^*f_0+\int_0^tP_{t-s}^*q^0_s\,ds,
 &q^0&=(c-\partial_x\beta)r^0-\beta r^1,\\
 r^1_t&=e^{at}P_t^*f_0'+\int_0^t\partial_xP_{t-s}^*q^0_s\,ds,\\
 r^2_t&=e^{2at}P_t^*f_0''+\int_0^te^{a(t-s)}\partial_xP_{t-s}^*q^1_s\,ds,
 &q^1&=\partial_x(c-\partial_x\beta)r^0+(c-2\partial_x\beta)r^1-\beta r^2 .
\end{align*}
By Assumption~\ref{fr1:A:state} and Lemma~\ref{fr1:L:kernel}(a) the three free
terms are bounded by $CE_t$, and the integral terms have kernels of
order $\mathsf M(t-s)^{-1/2}$ on $\X^3$. The Picard iterates therefore
converge in $\X^3$, and Lemma~\ref{fr1:L:gronwall} gives
$\max_j\|r^j\|_t\le Ce^{C\mathsf M^2}$. If an iterate satisfies
$r^1=\partial_xr^0$ and $r^2=\partial_xr^1$, then $q^0\in C^1$ with
$\partial_xq^0=q^1$, and Lemma~\ref{fr1:L:kernel}(b) shows that the next
iterate has the same property: $\partial_x\int_0^tP^*_{t-s}q^0_s\,ds
=\int_0^t\partial_xP^*_{t-s}q^0_s\,ds$ and
$\partial_x\int_0^t\partial_xP^*_{t-s}q^0_s\,ds
=\int_0^te^{a(t-s)}\partial_xP^*_{t-s}q^1_s\,ds$, the singularity being
integrable. The initial iterate $(P^*f_0,\partial_xP^*f_0,
\partial_x^2P^*f_0)$ has it. Uniform convergence of a sequence and of
its derivatives gives $r^1=\partial_xr^0$, $r^2=\partial_x^2r^0$ in
the limit, and for such a triple the first equation is
\eqref{fr1:eq:mild} by Lemma~\ref{fr1:L:kernel}(b). Hence $r^0=r$. Joint
continuity follows from the integral formulas by dominated
convergence. This proves (i).

\emph{Strong form.} It\^o's formula for $\psi(X_t)G_t$ gives
$m_t(\psi)=m_0(\psi)+\int_0^tm_s(\tfrac S2\psi''+(-ax+\beta_s)\psi'
+c_s\psi)\,ds$ for $\psi\in C_c^\infty$. Integrating by parts with (i)
and using continuity gives
$r_t(x)=f_0(x)+\int_0^t[\tfrac S2r_s''-((-ax+\beta_s)r_s)'+c_sr_s](x)\,ds$
for all $(t,x)$. The integrand is continuous in $(s,x)$, which is (ii).

\emph{Lower envelope.} In nondivergence form
$\partial_tr=\tfrac S2r''+(ax-\beta)r'+\tilde cr$ with
$\tilde c=a-\partial_x\beta+c\ge-(|a|+2\mathsf M)$. Fix $(t,x)$ and let
$dZ_v=(aZ_v-\beta(t-v,Z_v))\,dv+\sqrt S\,d\tilde w_v$, $Z_0=x$. By (ii)
and It\^o's formula,
$r_{t-v}(Z_v)\exp\int_0^v\tilde c(t-s,Z_s)\,ds$ is a bounded local
martingale on $[0,t]$, hence
\[
 r_t(x)=\E\Big[f_0(Z_t)\exp\int_0^t\tilde c(t-s,Z_s)\,ds\Big]
 \ge e^{-(|a|+2\mathsf M)T}\,\E f_0(Z_t).
\]
Let $Z^0$ solve $dZ^0=aZ^0dv+\sqrt S\,d\tilde w$, $Z^0_0=x$, and let
$\mathcal D=\exp\{-\int_0^t\beta S^{-1/2}d\tilde w
-\tfrac12\int_0^t\beta^2S^{-1}dv\}$, with $\beta$ evaluated along
$Z^0$. By Girsanov's theorem and Jensen's inequality,
\[
 \E f_0(Z_t)=\E[\mathcal Df_0(Z^0_t)]
 \ge\exp\big(\E\log\mathcal D+\E\log f_0(Z^0_t)\big)
 \ge k_0\exp\Big(-\frac{\mathsf M^2T}{2S}-\frac{\E(Z_t^0)^2}{2s_-}\Big),
\]
and $\E(Z^0_t)^2=e^{2at}x^2+S\int_0^te^{2as}ds\le e^{2|a|T}(x^2+ST)$.
This is (iii).

\emph{Fisher information.} Let $X^{x_0}$ be the solution started at
$x_0$, driven by $w$. The process $X^{x_0}-\sqrt Sw$ solves an
ordinary differential equation with a $C^2$ right side, so
$x_0\mapsto X^{x_0}_s$ is $C^2$ with derivative
$\Upsilon_s\in[e^{-(|a|+\mathsf M)T},e^{(|a|+\mathsf M)T}]$; in particular
$x_0\mapsto X_t^{x_0}$ is an increasing bijection of $\R$. For
$\psi\in C_c^1$ put
$\Psi(x_0)=\psi(X_t^{x_0})e^{\varpi(X_t^{x_0})}$. Then
$\partial_{x_0}\Psi=(\psi'+\psi\varpi')(X_t)e^{\varpi(X_t)}\Upsilon_t$,
so that $\psi'(X_t)e^{\varpi(X_t)}
=\partial_{x_0}\Psi/\Upsilon_t-\psi(X_t)\varpi'(X_t)e^{\varpi(X_t)}$.
The function $\Psi$ has compact support in $x_0$. Integration by parts
in $x_0$ against the $C^1$ weight $f_0G_t/\Upsilon_t$, followed by the
expectation over $w$, gives
\[
 \int\psi'e^{\varpi}r_t\,dx
 =\E\big[\psi'(X_t)e^{\varpi(X_t)}G_t\big]
 =-\E\big[\psi(X_t)e^{\varpi(X_t)}G_t\,\mathcal H_t\big],
\]
since $\partial_{x_0}\log(f_0G_t/\Upsilon_t)
=f_0'/f_0+\int_0^t(\partial_xc-\partial_x^2\beta)\Upsilon_s\,ds$ and the
weight carries the factor $\Upsilon_t^{-1}$. With
$\rho=e^{\varpi}r_t$, which is continuously differentiable, this reads
$\int\psi\rho'=\E[\psi(X_t)e^{\varpi(X_t)}G_t\mathcal H_t]$. Both sides
are continuous under uniform convergence of $\psi$ with supports in a
fixed compact set, so the identity holds for continuous $\psi$ with
compact support, and
\[
 2\int\psi\rho'-\int\psi^2\rho
 =\E\big[e^{\varpi(X_t)}G_t(2\psi(X_t)\mathcal H_t-\psi(X_t)^2)\big]
 \le\E\big[e^{\varpi(X_t)}G_t\mathcal H_t^2\big].
\]
Taking $\psi=\chi_n\rho'/\rho$, which is continuous with compact
support, with cutoffs $0\le\chi_n\uparrow1$ in $C_c^1$, the left side is $\int\chi_n(2-\chi_n)(\rho')^2/\rho$, and
monotone convergence gives the first inequality of (iv). For the
second, $|\mathcal H_t|\le e^{(|a|+\mathsf M)T}[K_0(1+|X_0|)+2\mathsf MTe^{(|a|+\mathsf M)T}]+\ell_\varpi$,
$e^{\varpi(X_t)}\le e^{|\varpi(0)|+\ell_\varpi|X_t|}$ and
$|X_t|\le e^{|a|T}(|X_0|+\mathsf MT)+|\zeta_t|$ with $\zeta_t$ a centred
Gaussian of variance at most $STe^{2|a|T}$ independent of $X_0$, whose
density has the Gaussian upper envelope of Assumption~\ref{fr1:A:state}.
\end{proof}

\section{Proofs of the theorems for bounded channels}\label{fr1:sec:proofs}

\begin{proof}[Proof of Theorem~\ref{fr1:T:reg}]
\emph{Step 1: reference measure.} Let $(\G_t)$ be the filtration of
Assumption~\ref{fr1:A:obs} and
$\Lambda_t=\exp\{\int_0^th_s(\mu_s)\,dY_s-\tfrac12\int_0^th_s(\mu_s)^2ds\}$.
Since $|h|\le\hb$, $\Lambda^{-1}=\exp\{-\int h\,dB-\tfrac12\int h^2\}$
is a $(\G_t)$ martingale under $\Pp$, and (since $\langle W,B\rangle=0$ by
independence, so $(W,B)$ is a two-dimensional $(\G_t)$ Brownian motion
under $\Pp$) under
$d\Q=\Lambda_T^{-1}d\Pp$ the pair $(W,Y)$ is a two-dimensional
$(\G_t)$ Brownian motion by Girsanov's theorem. It is therefore
independent of $\G_0$ and of $\mu_0$, whose law is unchanged because
$\Lambda_0=1$. The state $\mu$ is the strong solution of an equation
with Lipschitz drift driven by $W$, hence a functional of $(\mu_0,W)$,
and $(\mu_0,W)$ is independent of $Y$ under $\Q$. No statement is used
about the filtration generated by $(\mu_0,W,B)$, to which $Y$ need not
be adapted (Remark~\ref{fr1:R:weak}). By the formula of
\citet{kallianpurstriebel1968},
$\pi_t\psi=\rho_t(\psi)/\rho_t(1)$ with
$\rho_t(\psi)=\E_\Q[\psi(\mu_t)\Lambda_t\mid\F_t]$.

\emph{Step 2: gauge.} Under $\Q$ the state $\mu$ is a continuous
$(\G_t)$ semimartingale driven by $W$, which is independent of $Y$.
Formula \eqref{fr1:eq:IV} is an identity between stochastic integrals
and holds under the equivalent measure $\Q$ as well. With $\xi=\mu$ it
gives
\[
 \log\Lambda_t=\phi_t(\mu_t)
 -\int_0^t\sqrt S\,\partial_x\phi_s(\mu_s)\,dW_s
 -\tfrac12\int_0^tS(\partial_x\phi_s(\mu_s))^2ds
 +\int_0^tc_s(\mu_s)\,ds,
\]
\begin{equation}\label{fr1:eq:coef}
 c_s=\tfrac S2\big((\partial_x\phi_s)^2-\partial_x^2\phi_s\big)
 -b\,\partial_x\phi_s,\qquad
 \beta_s=b_0-S\,\partial_x\phi_s .
\end{equation}
This is the multiplicative transformation of robust filtering
\citep{davis1980} with a time dependent random gauge.

\emph{Step 3: freezing.} Under $\Q$, $(\mu_0,W)$ and $Y$ are
independent, the field $\phi$ is a functional of $Y$, and stochastic
integrals with respect to $W$ of integrands depending measurably on
the parameter $Y$ have versions that are the integrals with the
parameter frozen \citep{strickeryor1978}. Hence, for almost every path
of $Y$ and all $t\le T$,
\[
 \rho_t(\psi)=\E^W\Big[\psi(\mu_t)e^{\phi_t(\mu_t)}
 \mathcal E_t\exp\int_0^tc_s(\mu_s)\,ds\Big],
\]
\[
 \mathcal E_t=\exp\Big\{-\int_0^t\sqrt S\,\partial_x\phi_s(\mu_s)\,dW_s
 -\tfrac12\int_0^tS(\partial_x\phi_s(\mu_s))^2ds\Big\}.
\]
With the path frozen, $\partial_x\phi$ is bounded by $\Phi_T$, so
$\mathcal E$ is a martingale and under the measure with density
$\mathcal E_T$ the process $\mu$ solves
$d\mu=(-a\mu+\beta_s(\mu))\,ds+\sqrt S\,dw$ with a Brownian motion $w$.
By Definition~\ref{fr1:D:gauge} and Lemma~\ref{fr1:L:gauge}, the coefficients
\eqref{fr1:eq:coef} satisfy the hypotheses of Lemma~\ref{fr1:L:frozen} with
$\mathsf M=C(1+\Phi_T)^2$: indeed $\partial_x^2\beta=b_0''-S\partial_x^3\phi$
and $\partial_xc=\tfrac S2(2\partial_x\phi\,\partial_x^2\phi
-\partial_x^3\phi)+a(\partial_x\phi+x\partial_x^2\phi)
-b_0'\partial_x\phi-b_0\partial_x^2\phi$. Therefore
\[
 \rho_t(dx)=\rho_t(x)\,dx,\qquad\rho_t(x)=e^{\phi_t(x)}r_t(x),
\]
with $r$ the density of Lemma~\ref{fr1:L:frozen} for the frozen
coefficients. The field $r_t(x)=e^{-\phi_t(x)}\rho_t(x)$ is continuous
in $(t,x)$ and $\F_t$ measurable, because the measure $\rho_t$ is.

\emph{Step 4: the equation at each point.} A direct computation gives
the gauge identity
\[
 e^{\phi}\Big[\tfrac S2(e^{-\phi}\rho)''
 -\big((b-S\phi')e^{-\phi}\rho\big)'
 +\big(\tfrac S2(\phi'^2-\phi'')-b\phi'\big)e^{-\phi}\rho\Big]
 =\tfrac S2\rho''-(b\rho)'=L^*\rho .
\]
At fixed $x$, $t\mapsto r_t(x)$ is continuously differentiable by
Lemma~\ref{fr1:L:frozen}(ii), and
$d\,e^{\phi_t(x)}=e^{\phi_t(x)}h_t(x)\,dY_t$ by
Definition~\ref{fr1:D:gauge}. The product rule and the gauge identity give
the unnormalised equation
$d\rho_t(x)=L^*\rho_t(x)\,dt+\rho_t(x)h_t(x)\,dY_t$ at every $x$.
Integrating in $x$, with the envelope of Step~5 and the stochastic
Fubini theorem, $d\rho_t(1)=\rho_t(1)\,\pi_th_t\,dY_t$, so
$\rho_t(1)=\varrho_t$. It\^o's formula for $f=\rho/\varrho$ gives
\[
 df_t(x)=L^*f_t(x)\,dt+f_t(x)u_t(x)\,(dY_t-\pi_th_t\,dt).
\]
The innovation process $\bar B$ is an $(\F_t)$ Brownian motion because
the drift is bounded \citep{fujisakikallianpurkunita1972}. This is
(R1).

\emph{Step 5: envelopes.} By Definition~\ref{fr1:D:gauge},
$|\phi_t(x)|\le\Phi_T(1+|x|)$ and
\[
 \rho'=e^{\phi}(r'+\phi'r),\qquad
 \rho''=e^{\phi}(r''+2\phi'r'+(\phi''+\phi'^2)r).
\]
Lemma~\ref{fr1:L:frozen}(i),(iii) and
$e^{\Phi|x|}\varphi_{\omega}(x)\le e^{\Phi^2\omega}\sqrt2\,\varphi_{2\omega}(x)$ give
\eqref{fr1:eq:env} for $\rho$ in place of $f$, and Lemma~\ref{fr1:L:frozen}(iv)
with $\varpi=\phi_t$, $\ell_\varpi=\Phi_T$ bounds
$\int(\rho_t')^2/\rho_t$. Dividing by $\varrho_t$ gives
\eqref{fr1:eq:env}, since $J$ is homogeneous of degree one. For the
bounds at times $s\le t$, Lemma~\ref{fr1:L:frozen} is applied on $[0,t]$
with $\mathsf M_t=C(1+\Phi_t)^2$, its constants for the horizon $T$
serving as upper bounds for every $t\le T$. All constants are therefore
continuous nondecreasing functions of $\Phi_t$ and
$\sup_{s\le t}|\log\varrho_s|$. These two processes are adapted,
nondecreasing and continuous in $t$: the fields
$\partial_x^j\phi_t$ and their weighted versions are continuous in $t$
in the supremum norm by the proof of Lemma~\ref{fr1:L:gauge}, and
$\varrho$ is continuous. Hence $A$ can be chosen adapted, nondecreasing
and continuous, and it is of the form \eqref{fr1:eq:Aform} because
$\mathsf M^2\le C(1+\Phi^4)$.

\emph{Step 6: clauses.} If $n<A_0$ then $\tau_n=0$ and the integrals
over $[0,T\wedge\tau_n]$ in (R5) and (R6) vanish. If $n\ge A_0$, then
by the continuity of $A$ the bounds \eqref{fr1:eq:env} hold with
$A\le n$ on the closed interval $[0,T\wedge\tau_n]$; write $C_n$ for
constants depending on $n$.
(R2): the second moment and $J$ are finite, $V_t>0$ for a density, and
$f|\log f|\le C_n(1+x^2)e^{-x^2/n}$. (R3): Step~3 and
Lemma~\ref{fr1:L:frozen}(i); $L^*f_t(x)$ is a measurable functional of
the continuous adapted field, and $u_t=h_t-\pi_th_t$ is predictable
because the loadings $\theta^j_t$ are predictable and $p_t$,
$\int\psi_jf_t$ and $\int h^\flat(x,p_t)f_t(x)\,dx$ are continuous and
adapted. (R4): the same integrable
bound and dominated convergence. (R5): each of $|a|f$, $|a||x||f'|$,
$|b_0'|f$, $|b_0||f'|$ and $\tfrac S2|f''|$, multiplied by
$1+|\log f|$, is at most $C_n(1+|x|)^3e^{-x^2/n}$, and
$\int fu^2\le4\hb^2$; there is no jump term. (R6): the integrand
$[(1+|\log f|)f|u|]^2$ is at most the deterministic function
$C_n(1+x^2)^2e^{-2x^2/n}$. (R7): $f$, $xf$, $bf\log f$, $f'$,
$f'\log f$ and $f\log f$ are bounded by $C_n(1+|x|)^3e^{-x^2/n}$ and
vanish at infinity; $\int|b||f'|$, $J$ and
$\int|(f\log f)'|=\int|1+\log f||f'|$ are finite.
\end{proof}

\begin{proof}[Proof of Theorem~\ref{fr1:T:bal}]
The pathwise balance is the entropy balance theorem of
Chapter~\ref{ch:mechanism-fragility}, whose hypothesis is
Theorem~\ref{fr1:T:reg}; $K=0$,
$\operatorname{div}b=b'=-a+b_0'$, and $J\ge1/V$ is part of that
theorem. $I_t\le2\hb^2$ since $|u|\le2\hb$, and
$2I_t\le\ell^2V_t$ as in Corollary~\ref{fr1:C:floor}.

Assume the moment condition. By Lemma~\ref{fr1:L:gauge},
$\E\Phi_T^8<\infty$, and $\sup_{t\le T}|\log\varrho_t|$ has all moments
because $|\pi h|\le\hb$. By \eqref{fr1:eq:env} and \eqref{fr1:eq:Aform},
$\Xi:=\sup_{t\le T}\log^+\|f_t\|_\infty\le\log A_T$ is square
integrable. Since $H_t\ge-\log\|f_t\|_\infty$ and
$H_t\le\tfrac12\log(2\pi eV_t)$ with
$V_t\le N_t:=\E[\sup_{s\le T}\mu_s^2\mid\F_t]$, and
$(\log^+v)^2\le v^2$, Doob's inequality for the martingale $N$ gives
$\E\sup_{t\le T}N_t^2\le4\,\E\sup_{s\le T}\mu_s^4<\infty$ and hence
$\E\sup_{t\le T}H_t^2<\infty$. Next
$\int f|\log f|=H+2\int f\log^+f\le H_t+2\Xi$, so
$|g_t|\le2\hb(|H_t|+2\Xi)$ and $\E\int_0^Tg_t^2dt<\infty$. Thus $M$
is a square-integrable martingale. Taking expectations in the balance,
$\pi(b')$ and $I$ are bounded and $J\ge0$, so
$\E\int_0^TJ<\infty$ and the identity in expectation holds.
\end{proof}

\begin{remark}[what this discharges and what remains]\label{fr1:R:scope6}
Remark~\ref{fr:rem:scope} places beyond the method of
Section~\ref{sec:filter-regularity} filter regularity for
strategic order flow with a nonlinear conditional mean and for history
dependent loadings. For a scalar state with $S>0$, bounded responses
and an initial density as in Assumption~\ref{fr1:A:state}, both are
theorems: nonlinear responses $h^\flat(\mu_t,p_t)$ under (H2) and
(H3), and public bounded predictable loadings of bounded response
shapes under (H1). A history dependent loading of the linear response
$\mathsf x=b_t(\mu-p)$, which is unbounded and outside
Assumption~\ref{fr1:A:obs}, is treated in
Sections~\ref{lf:sec:results} to~\ref{lf:sec:scope}: for a linear state
with $S\ge0$ and an initial law with a Gaussian factor it is a theorem
(Theorem~\ref{lf:T:reg}). The following remain assumptions for
nonlinear channels: the mixed linear plus bounded channel of
Remark~\ref{fr1:R:essential}(ii); drifts of superlinear growth; states
with jumps, in particular infinite-activity jumps, combined with a
nonlinear channel; a nonlinear channel with $S=0$; initial laws
outside Assumption~\ref{fr1:A:state}; and the vector case, which is
described in Remark~\ref{fr1:R:essential}(vi) and not proved.
Remark~\ref{lf:R:scope} lists what remains open for the linear
response. A
numerical check in the companion repository integrates a feedback
channel $h=1.2\tanh(1.5(x-\pi_tx))$ on a grid and reproduces the
pathwise balance with a residual that decreases with the time step
(from $3\times10^{-2}$ to about $10^{-3}$ over a sixteenfold
refinement). It is a consistency check of the identities and not
evidence for the analytic clauses.
\end{remark}
\par\endgroup

% ===== module lf: linear order flow with a history-dependent loading =====
\begingroup
\providecommand{\E}{}\renewcommand{\E}{\mathbb E}
\providecommand{\R}{}\renewcommand{\R}{\mathbb R}
\providecommand{\F}{}\renewcommand{\F}{\mathcal F}
\providecommand{\G}{}\renewcommand{\G}{\mathcal G}
\providecommand{\Pp}{}\renewcommand{\Pp}{\mathbb P}
\providecommand{\Q}{}\renewcommand{\Q}{\mathbb Q}
\providecommand{\Wm}{}\renewcommand{\Wm}{\mathbb W}
\providecommand{\Cs}{}\renewcommand{\Cs}{\mathcal C}
\providecommand{\cA}{}\renewcommand{\cA}{\mathcal A}
\providecommand{\cB}{}\renewcommand{\cB}{\mathcal B}
\providecommand{\fc}{}\renewcommand{\fc}{\mathfrak c}
\providecommand{\fe}{}\renewcommand{\fe}{\mathfrak e}
\providecommand{\fs}{}\renewcommand{\fs}{\mathfrak s}
\providecommand{\ld}{}\renewcommand{\ld}{\mathsf T}
\providecommand{\lfW}{}\renewcommand{\lfW}{\mathsf W}

\section{Linear order flow with a history-dependent loading}\label{lf:sec:results}

The linear equilibria of Chapter~\ref{sec:cap} use an informed order
rate that is linear in the pricing error, $\ld_t(\mu_t-p_t)$, and the
filter-regularity assumption of Chapter~\ref{sec:mu} is invoked for
such rules with a loading $\ld_t$ that may depend on the whole public
history. This response is unbounded, so it is outside
Theorem~\ref{fr1:T:reg}, and its loading is not constant, so it is
outside the Gaussian convolution lemma of
Section~\ref{sec:filter-regularity}. The remaining sections of this
appendix prove the regular filter assumption for this rule when the
state is scalar and linear. A linear channel with a public
loading leaves the filter conditionally Gaussian
\citep{liptsershiryaev2001,makowski1986}: the conditional
variance solves a Riccati equation driven by the squared loading along
the observed path, and the history dependence enters the shape of the
filter nowhere else. For a state with diffusion coefficient $S\ge0$,
an initial law that is a Gaussian convolution, and loadings and
intercepts that are square integrable in time along almost every path,
clauses \textup{(R1)--(R7)} hold and the entropy balance holds path by
path (Theorems~\ref{lf:T:rep} and~\ref{lf:T:reg}); it holds in
expectation under an integrability condition on the loading
(Theorem~\ref{lf:T:exp}). For a Gaussian prior the expectation form
holds with finite terms if and only if the expected cumulative
information rate is finite (Corollary~\ref{lf:C:gauss}). Bounded
loadings satisfy every hypothesis (Corollary~\ref{lf:C:bdd}); unbounded
loadings are handled by stopping. The closed loop in which the price is
the conditional mean exists for a bounded loading and a Gaussian prior
(Proposition~\ref{lf:P:loop}). What stays open is listed in
Remark~\ref{lf:R:scope}: mixing laws without Gaussian tails, the sum of
a linear and a bounded nonlinear channel, jumps together with a
history-dependent loading, existence of the closed loop for unbounded
loadings or non-Gaussian priors, and the vector state.

Notation follows Section~\ref{sec:filter-regularity} and the preceding
sections: $\varphi_v(z)=(2\pi v)^{-1/2}e^{-z^2/(2v)}$, primes are
derivatives in $x$, and $T>0$ is a fixed time horizon. The strategic
loading is written $\ld_t$ to keep it apart from the horizon; it is the
coefficient $b$ of the linear rules of Chapter~\ref{sec:cap} and the
coefficient $T$ of Remark~\ref{fr:rem:jumps}. For $z\in\R^k$, $|z|$ is
the Euclidean norm and $z\cdot z'$ the inner product, and
$a^+=\max(a,0)$. In these sections $\Xi_t$ is the cumulative squared
size of the coefficients defined in \eqref{lf:eq:int}, $\cA_t$ and
$\cB_t$ are the statistics of Definition~\ref{lf:D:stat}, and
$\bar\kappa$ is a bound of the squared loading; the envelope process
$A_t$ and the modulus $\kappa(\cdot)$ of the preceding sections do not
occur.

\subsection{Model}

\begin{assumption}[state and initial law]\label{lf:A:state}
Let $(\Omega,\G,(\G_t)_{t\le T},\Pp)$ satisfy the usual conditions and
carry $\G_0$-measurable independent random variables $\xi$ and $\zeta$
and independent $(\G_t)$ Brownian motions $W$ (scalar) and $B$ (with
values in $\R^k$). The law of $\zeta$ is $N(0,v_0)$ with $v_0>0$. The law
$\Gamma_0$ of $\xi$ satisfies $\int e^{\delta\xi^2}\Gamma_0(d\xi)<\infty$
for some $\delta>0$. The state is
\[
 d\mu_t=-a\mu_t\,dt+\sqrt S\,dW_t,\qquad \mu_0=\xi+\zeta,\qquad
 a\in\R,\ S\ge0 .
\]
\end{assumption}
The initial law is $\Gamma_0*N(0,v_0)$. A Gaussian prior is the case
$\Gamma_0=\delta_{x_0}$, and finite Gaussian mixtures with a common
variance are the case of finite support. Requiring $\xi$ and $\zeta$ on
the space is no restriction: a state with initial law
$\Gamma_0*N(0,v_0)$ can be split in this way on an enlargement by an
independent uniform variable, and the filter given the observations is
unaffected. The diffusion coefficient may vanish.

Let $\Cs=C([0,T];\R^k)$ with its canonical filtration $(\Cs_t)$, where
$\Cs_t$ is generated by the coordinates up to time $t$.

\begin{assumption}[observation]\label{lf:A:obs}
There is a continuous $(\G_t)$ adapted process $Y$ with values in
$\R^k$ such that
\begin{equation}\label{lf:eq:obs}
 dY_t=(c_t\mu_t+e_t)\,dt+dB_t,\qquad Y_0=0,\qquad
 c_t=\fc(t,Y),\quad e_t=\fe(t,Y),
\end{equation}
where $\fc,\fe:[0,T]\times\Cs\to\R^k$ are predictable with respect to
$(\Cs_t)$, and
\begin{equation}\label{lf:eq:int}
 \Xi_T<\infty\quad\text{almost surely,}\qquad
 \Xi_t:=\int_0^t\big(|c_s|^2+|e_s|^2\big)\,ds .
\end{equation}
Let $(\F_t)\subseteq(\G_t)$ be the usual augmentation of the filtration
of $Y$.
\end{assumption}
The loading $c$ and the intercept $e$ are nonanticipative functionals of
the observed path. Predictability on path space implies that
$\fc(t,y)$ and $\fe(t,y)$ depend on $y$ only through its restriction to
$[0,t]$. No bound and no moment condition is imposed on $c$ and $e$;
\eqref{lf:eq:int} is a pathwise condition.

\begin{remark}[strategic order flow]\label{lf:R:dict}
The order flow of Chapter~\ref{sec:cap} with a linear rule is
$dQ_t=\ld_t(\mu_t-p_t)\,dt+\sigma_z\,dW^z_t$, $\sigma_z>0$, with a
loading $\ld_t=\ld(t,Q_{[0,t]})$ and a public price
$p_t=p(t,Q_{[0,t]})$. With $Y=Q/\sigma_z$ this is \eqref{lf:eq:obs}
with $k=1$,
\[
 c_t=\ld_t/\sigma_z,\qquad e_t=-\ld_tp_t/\sigma_z .
\]
If the public also observes the record
$dD_t=\sqrt\rho\,\mu_t\,dt+dB'_t$ of Chapter~\ref{sec:mu}, then $k=2$,
$c_t=(\sqrt\rho,\ld_t/\sigma_z)$ and $e_t=(0,-\ld_tp_t/\sigma_z)$, and
the functionals may depend on the past of both $D$ and $Q$. Condition
\eqref{lf:eq:int} reads $\int_0^T\ld_t^2(1+p_t^2)\,dt<\infty$. It holds
when $\ld$ is bounded and $p$ is continuous, and more generally when
$\ld$ is locally bounded (bounded on $[0,\varsigma_j]$ for stopping
times $\varsigma_j\uparrow\infty$) and $p$ is continuous, since then the
integral is finite on each $[0,\varsigma_j\wedge T]$ and
$\varsigma_j>T$ for large $j$. Constant loadings are the case treated
in Section~\ref{sec:filter-regularity}. No hypothesis that two
observation histories coincide is needed, in contrast with
Remark~\ref{fr:rem:jumps}, because the filter is computed in the
filtration of $Y$ itself.
\end{remark}

\begin{remark}[weak formulation and existence]\label{lf:R:weak}
As in Remark~\ref{fr1:R:weak}, Assumption~\ref{lf:A:obs} takes a
solution of the functional equation \eqref{lf:eq:obs} as given on some
filtered space; $Y$ need not be a functional of $(\mu_0,W,B)$. A
solution exists when the loading is bounded and the intercept has
linear growth, $|\fc(t,y)|\le K$ and
$|\fe(t,y)|\le K(1+\sup_{s\le t}|y_s|)$. To see this, take a space on
which $(W,Y)$ is a Brownian motion independent of $(\xi,\zeta)$, put
$h_t=\fc(t,Y)\mu_t+\fe(t,Y)$ and
$\Lambda_t=\exp\{\int_0^th_s\cdot dY_s-\tfrac12\int_0^t|h_s|^2ds\}$.
Conditionally on $(\xi,\zeta,W)$ the path of $\mu$ is fixed and bounded,
so $h$ is a nonanticipative functional of the Brownian motion $Y$ of
linear growth, and the conditional mean of $\Lambda_T$ is one by the
criterion of Bene\v{s} \citep[Section~3.5]{karatzasshreve1991}; the
stochastic integral with $(\xi,\zeta,W)$ held fixed is identified with
the integral of the frozen functional as in the freezing step of
Section~\ref{lf:sec:proofrep}. Hence $\E\Lambda_T=1$, and under the
measure with density $\Lambda_T$ the process $B=Y-\int_0^\cdot h_s\,ds$
is a Brownian motion independent of $W$ and of $(\xi,\zeta)$ by
Girsanov's theorem. This covers a bounded loading against a linear
price rule that is a pathwise functional of linear growth, for instance
$p_t=\lambda_tQ_t$ or $p_t=\int_0^t\lambda_s\,dQ_s$ with a
deterministic $\lambda$ of bounded variation (after an integration by
parts). For unbounded loadings existence can fail through explosion of
$\int|c|^2$, and \eqref{lf:eq:int} is then part of what is assumed. The
theorems below hold for every solution.
\end{remark}

\subsection{The filter statistics}

Write $\alpha_t=|c_t|^2$.

\begin{lemma}[conditional variance]\label{lf:L:riccati}
Let $\alpha\ge0$ be integrable on $[0,T]$. The equation
\begin{equation}\label{lf:eq:riccati}
 \dot\gamma_t=S-2a\gamma_t-\alpha_t\gamma_t^2,\qquad\gamma_0=v_0,
\end{equation}
has a unique absolutely continuous solution on $[0,T]$, and
\[
 v_0\exp\Big(-2a^+t-v_+\int_0^t\alpha_s\,ds\Big)\le\gamma_t\le\bar\gamma_t\le v_+,
\]
where $\bar\gamma$ solves $\dot{\bar\gamma}=S-2a\bar\gamma$,
$\bar\gamma_0=v_0$, and $v_+=\sup_{t\le T}\bar\gamma_t$.
\end{lemma}
\begin{proof}
The right side is locally Lipschitz in $\gamma$ with an integrable
constant, so a unique solution exists up to a possible exit time from
compact subsets of $(0,\infty)$. Since $\alpha\gamma^2\ge0$,
$\dot\gamma\le S-2a\gamma$ gives $\gamma\le\bar\gamma$ by comparison,
and then, while $\gamma>0$, $\dot\gamma\ge-(2a^++\alpha v_+)\gamma$
gives the lower bound. The two bounds exclude an exit before $T$.
\end{proof}

\begin{definition}[filter statistics]\label{lf:D:stat}
Under Assumptions~\ref{lf:A:state} and~\ref{lf:A:obs}, let $\gamma$ be
the solution of \eqref{lf:eq:riccati} with $\alpha_t=|c_t|^2$, path by
path, and put
\begin{align*}
 \Psi_t&=\exp\Big(-\int_0^t(a+\alpha_s\gamma_s)\,ds\Big),\\
 dm^0_t&=-am^0_t\,dt+\gamma_tc_t\cdot d\bar B^0_t,\quad m_0^0=0,\qquad
 d\bar B^0_t=dY_t-(c_tm^0_t+e_t)\,dt,\\
 \cA_t&=\int_0^t\Psi_sc_s\cdot d\bar B^0_s,\qquad
 \cB_t=\int_0^t\Psi_s^2\alpha_s\,ds .
\end{align*}
For $\xi\in\R$ put $m^\xi_t=m^0_t+\Psi_t\xi$, and define the random
probability measure and density
\begin{equation}\label{lf:eq:f}
 w_t(d\xi)=\frac{e^{\xi\cA_t-\frac12\xi^2\cB_t}\,\Gamma_0(d\xi)}
 {\int e^{\eta\cA_t-\frac12\eta^2\cB_t}\,\Gamma_0(d\eta)},\qquad
 f_t(x)=\int\varphi_{\gamma_t}(x-m^\xi_t)\,w_t(d\xi).
\end{equation}
Finally $\hat\xi_t=\int\xi\,w_t(d\xi)$, $m_t=m^0_t+\Psi_t\hat\xi_t$,
$V_t=\gamma_t+\Psi_t^2\int(\xi-\hat\xi_t)^2w_t(d\xi)$ and
$\bar B_t=Y_t-\int_0^t(c_sm_s+e_s)\,ds$.
\end{definition}
The linear equation for $m^0$ has the explicit solution
$m^0_t=\Psi_t\int_0^t\Psi_s^{-1}\gamma_sc_s\cdot(dY_s-e_s\,ds)$. All
integrals exist by \eqref{lf:eq:int} and Lemma~\ref{lf:L:riccati}, and
the five processes $(\gamma,\Psi,m^0,\cA,\cB)$ are continuous and
$(\F_t)$ adapted. For the two stochastic integrals this holds because
$Y$ is a $(\G_t)$ semimartingale adapted to the smaller filtration
$(\F_t)$, hence an $(\F_t)$ semimartingale by Stricker's theorem, and
the stochastic integrals of $(\F_t)$ predictable integrands are the
same in both filtrations: they are limits in probability of integrals
of simple $(\F_t)$ predictable integrands, and $\F_t$ is complete.
Since $e^{\xi\cA}\le e^{\delta\xi^2/2+\cA^2/(2\delta)}$, the integrals
over $\Gamma_0$ converge, and $w_t$, $\hat\xi_t$, $m_t$, $V_t$ and
$f_t(x)$ are continuous in $t$. The density $f_t$ is the Gaussian
convolution $\Gamma_t*\varphi_{\gamma_t}$, where $\Gamma_t$ is the image
of $w_t$ under $\xi\mapsto m^\xi_t$; it has mean $m_t$ and variance
$V_t$. The process $m^\xi$ solves the same linear equation as $m^0$
with initial value $\xi$:
$dm^\xi=-am^\xi\,dt+\gamma c\cdot(dY-(cm^\xi+e)\,dt)$.

\subsection{Results}

The clauses \textup{(R1)--(R7)} are those listed in
Section~\ref{sec:filter-regularity}, read for the observation
\eqref{lf:eq:obs}: the response is $u_t(x)=c_t(x-m_t)\in\R^k$, the
forward operator is $L^*f=(axf)'+\tfrac S2f''$, there are no jumps, and
\[
 H_t=-\int f_t\log f_t,\quad I_t=\tfrac12\pi_t|u_t|^2
 =\tfrac12|c_t|^2V_t,\quad
 g_t=-\int f_t\log f_t\,u_t,\quad J_t=\int\frac{(f_t')^2}{f_t}.
\]

\begin{theorem}[the filter is a Gaussian convolution with a Riccati variance]\label{lf:T:rep}
Let Assumptions~\ref{lf:A:state} and~\ref{lf:A:obs} hold.
\begin{enumerate}[label=(\roman*)]
\item For every $t\le T$, the conditional law of $(\xi,\mu_t)$ given
 $\F_t$ is $w_t(d\xi)\,\varphi_{\gamma_t}(x-m^\xi_t)\,dx$. In
 particular $f_t$ is the conditional density of $\mu_t$ given $\F_t$,
 the conditional law of $\mu_t$ given $\F_t\vee\sigma(\xi)$ is
 $N(m^\xi_t,\gamma_t)$ evaluated at the realised $\xi$, and
 $m_t=\E[\mu_t\mid\F_t]$, $V_t=\operatorname{Var}(\mu_t\mid\F_t)$.
\item $\bar B$ is an $(\F_t)$ Brownian motion on $[0,T]$.
\end{enumerate}
\end{theorem}
The history dependence of the loading enters the filter only through
the five statistics, and it enters the shape of the conditional law
given $\xi$ only through the variance $\gamma_t$, which is a functional
of the path of $|c|^2$. For bounded loadings and Gaussian priors the
statement belongs to the theory of conditionally Gaussian processes of
\citet[Chapters~11 and~12]{liptsershiryaev2001b}. The points needed for
the equilibrium theory are the absence of any bound on $c$ and $e$, the
weak formulation with feedback, and the non-Gaussian initial law.

\begin{theorem}[regular filter, pathwise balance and Ville inequality]\label{lf:T:reg}
Let Assumptions~\ref{lf:A:state} and~\ref{lf:A:obs} hold. The field
$f_t(x)$ of \eqref{lf:eq:f} is jointly continuous in $(t,x)$ together
with $f'$ and $f''$, strictly positive, and satisfies
\textup{(R1)--(R7)} on $[0,T]$ with the localisers
\[
 \tau_n=\inf\{t\le T:\Xi_t+|\cA_t|+|m^0_t|\ge n\},\qquad
 \inf\emptyset=\infty,\qquad n\ge1 .
\]
Consequently, simultaneously for $t\le T$,
\begin{equation}\label{lf:eq:bal}
 H_t-H_0+\int_0^tI_r\,dr=\int_0^tP_r\,dr+M_t,\qquad
 P_t=-a+\tfrac S2J_t,\qquad M_t=\int_0^tg_r\cdot d\bar B_r,
\end{equation}
with $I_t=\tfrac12|c_t|^2V_t$ and $V_t^{-1}\le J_t\le\gamma_t^{-1}$.
Moreover the Ville inequality of Chapter~\ref{ch:mechanism-fragility}
applies on $[0,T]$: for $\lambda>0$ and $0<\delta'<1$, with probability
at least $1-\delta'$ every $(\F_t)$ stopping time $\tau\le T$ satisfies
\begin{equation}\label{lf:eq:ville}
 H_\tau-H_0+\int_0^\tau I_t\,dt\ge\int_0^\tau
 \Big(-a+\frac S{2V_t}\Big)dt-\frac\lambda2\int_0^\tau|g_t|^2dt
 -\frac{\log(1/\delta')}\lambda .
\end{equation}
\end{theorem}

\begin{theorem}[balance in expectation]\label{lf:T:exp}
Under the hypotheses of Theorem~\ref{lf:T:reg} assume
\begin{equation}\label{lf:eq:E}
 \E\int_0^T|c_t|^2(1+V_t)\,dt<\infty .
\end{equation}
Then $\E\sup_{t\le T}|H_t|<\infty$, $M$ is a martingale on $[0,T]$,
$\E\int_0^TJ_t\,dt<\infty$ if $S>0$, and for $t\le T$
\[
 \E H_t-\E H_0+\int_0^t\E I_r\,dr
 =-at+\frac S2\int_0^t\E J_r\,dr .
\]
\end{theorem}

\begin{corollary}[Gaussian prior]\label{lf:C:gauss}
Let $\Gamma_0=\delta_{x_0}$. Then $f_t=\varphi_{\gamma_t}(\cdot-m_t)$
with $dm_t=-am_t\,dt+\gamma_tc_t\cdot d\bar B_t$, $m_0=x_0$, and
\[
 H_t=\tfrac12\log(2\pi e\gamma_t),\qquad I_t=\tfrac12|c_t|^2\gamma_t,\qquad
 J_t=\gamma_t^{-1},\qquad M\equiv0 .
\]
The balance \eqref{lf:eq:bal} is the Riccati equation
\eqref{lf:eq:riccati} divided by $2\gamma_t$; it holds on every path
with no exceptional set beyond that of \eqref{lf:eq:int}. Its
expectation form holds with all terms finite if and only if
$\E\int_0^TI_t\,dt<\infty$.
\end{corollary}

\begin{corollary}[bounded loading]\label{lf:C:bdd}
Let $|c_t|^2\le\bar\kappa$ for a constant $\bar\kappa>0$, with $e$ as in
Assumption~\ref{lf:A:obs}. Then \eqref{lf:eq:E} holds, so the
conclusions of Theorems~\ref{lf:T:reg} and~\ref{lf:T:exp} hold without
further hypotheses, and $2I_t\le\bar\kappa V_t$. If $a\ge0$, the stopped
scalar noise floor of Chapter~\ref{ch:mechanism-fragility} holds with
its constant $\kappa$ equal to $\bar\kappa$ and with $\bar K=0$: for
every $(\F_t)$ stopping time $\tau\le T$ with $\E\tau>0$,
\[
 \bar V\ge\frac{\sqrt{\mathsf A^2+\bar\kappa S}-\mathsf A}{\bar\kappa},\qquad
 \mathsf A=a+\frac{\E(H_\tau-H_0)}{\E\tau},\qquad
 \bar V=\frac{\E\int_0^\tau V_t\,dt}{\E\tau}.
\]
For the order flow of Remark~\ref{lf:R:dict}, $\bar\kappa$ is a bound
of $\ld_t^2/\sigma_z^2$, or of $\rho+\ld_t^2/\sigma_z^2$ with a record.
\end{corollary}

In the linear equilibria of Chapter~\ref{sec:cap} the price is the
Bayesian price, $p_t=m_t$. The intercept $e=-(\ld/\sigma_z)m$ is then
defined through the filter that the observation generates.

\begin{proposition}[closed loop with the Bayesian price]\label{lf:P:loop}
\begin{enumerate}[label=(\roman*)]
\item Let Assumptions~\ref{lf:A:state} and~\ref{lf:A:obs} hold for the
 order flow of Remark~\ref{lf:R:dict}, and let $p_t=m_t$ for $t\le T$.
 Then the component of $\bar B$ in the flow channel is
 $Q/\sigma_z$: the normalised order flow is a Brownian motion of the
 public filtration, and the conditional variance of
 Definition~\ref{lf:D:stat} solves
 $\dot\gamma=S-2a\gamma-(\ld_t^2/\sigma_z^2)\gamma^2$ along the observed
 path, with $\rho+\ld_t^2/\sigma_z^2$ in place of $\ld_t^2/\sigma_z^2$
 when the record is observed.
\item Let $\Gamma_0=\delta_{x_0}$ and let $\fc^Q:[0,T]\times\Cs\to\R$ be
 predictable with $|\fc^Q|\le K$. Then there is a filtered space on
 which Assumptions~\ref{lf:A:state} and~\ref{lf:A:obs} hold with
 $k=1$, $c_t=\fc^Q(t,Y)$ and $e_t=-c_tm_t$, where
 $m_t=\E[\mu_t\mid\F_t]$. The same holds with $k=2$ for
 $c_t=(\sqrt\rho,\fc^Q(t,Y))$, $\rho>0$, and $e_t=(0,-\fc^Q(t,Y)m_t)$.
\end{enumerate}
\end{proposition}

\begin{remark}[how the closed loop fits Assumption~\ref{lf:A:obs}]\label{lf:R:loop}
In part (i) of Proposition~\ref{lf:P:loop} the intercept $e=-cm$ is an
$(\F_t)$ predictable process that is defined through a stochastic
integral. Every $(\F_t)$ predictable process is, after a modification at
$t=0$, indistinguishable from a predictable functional of the path $Y$,
by the standard reduction from a completed filtration to the raw one
\citep[Chapter~IV]{dellacheriemeyer1978}; the functional depends on the
law of the given solution. In this sense Assumption~\ref{lf:A:obs}
covers the loop, and the theorems apply to each given solution of it for
which \eqref{lf:eq:int} holds. Part (ii) proves that a solution exists
for a Gaussian prior and a bounded loading. For unbounded loadings and
for non-Gaussian priors, existence of the closed loop is not proved
here.
\end{remark}

\section{A Gaussian functional with a rough linear term}\label{lf:sec:fk}

The filter with the observation path held fixed is the expectation of
the exponential of a linear and a negative quadratic functional of a
Gaussian process. The linear functional contains the path
$Z=\int c\cdot dY$, which is continuous and not of bounded variation.
The following lemma evaluates the expectation for an arbitrary
continuous $Z$.

Fix $t\in(0,T]$, $a\in\R$, $S\ge0$, $v_0>0$ and $x_0\in\R$. Let
$\alpha\ge0$ and $\varkappa$ be integrable functions on $[0,t]$ and let
$Z:[0,t]\to\R$ be continuous with $Z_0=0$. On some probability space let
$\lfW$ be a Brownian motion and $\zeta\sim N(0,v_0)$ an independent
variable, and
\[
 X_s=e^{-as}(x_0+\zeta)+\sqrt S\int_0^se^{-a(s-r)}d\lfW_r,
\]
\begin{equation}\label{lf:eq:G}
 \mathcal U_t=\exp\Big(X_tZ_t+\int_0^t(aZ_s-\varkappa_s)X_s\,ds
 -\sqrt S\int_0^tZ_s\,d\lfW_s-\frac12\int_0^t\alpha_sX_s^2\,ds\Big).
\end{equation}
Let $\gamma$ solve \eqref{lf:eq:riccati} with this $\alpha$, let
$\Psi_s=\exp(-\int_0^s(a+\alpha\gamma)\,dr)$, let $n^0$ solve the
linear equation
\[
 \dot n^0_s=-an^0_s-SZ_s+\gamma_s\big(aZ_s-\varkappa_s-\alpha_sn^0_s\big),
 \qquad n^0_0=0,
\]
and put
\begin{align*}
 M^0_t&=n^0_t+\gamma_tZ_t,\qquad
 \cA_t=\Psi_tZ_t+\int_0^t(aZ_s-\varkappa_s-\alpha_sn^0_s)\Psi_s\,ds,\qquad
 \cB_t=\int_0^t\alpha_s\Psi_s^2\,ds,\\
 \log C^0_t&=\int_0^t\Big((aZ_s-\varkappa_s)n^0_s
 -\tfrac12\alpha_s\big((n^0_s)^2+\gamma_s\big)+\tfrac S2Z_s^2\Big)ds
 +n^0_tZ_t+\tfrac12\gamma_tZ_t^2 .
\end{align*}

\begin{lemma}[Gaussian functional]\label{lf:L:fk}
For every bounded Borel $\psi$,
\[
 \E\big[\psi(X_t)\,\mathcal U_t\big]
 =C^0_t\,e^{x_0\cA_t-\frac12x_0^2\cB_t}
 \int\psi(x)\,\varphi_{\gamma_t}\big(x-M^0_t-\Psi_tx_0\big)\,dx .
\]
\end{lemma}
\begin{proof}
\emph{Step 1: removal of the stochastic integral.} The exponential
$\mathcal E=\exp\{-\sqrt S\int_0^tZ\,d\lfW-\tfrac S2\int_0^tZ^2ds\}$ has
a deterministic integrand and mean one. Under the measure
$\tilde\Pp=\mathcal E\,\Pp$ the process
$\tilde\lfW=\lfW+\sqrt S\int_0^\cdot Z\,ds$ is a Brownian motion
independent of $\zeta$, and
\[
 dX_s=(-aX_s+d_s)\,ds+\sqrt S\,d\tilde\lfW_s,\qquad d_s=-SZ_s .
\]
With $\ell=aZ-\varkappa$ and
$\mathcal K_s=\exp\int_0^s(\ell_rX_r-\tfrac12\alpha_rX_r^2)\,dr$,
\begin{equation}\label{lf:eq:step1}
 \E[\psi(X_t)\mathcal U_t]
 =e^{\frac S2\int_0^tZ^2}\,\tilde\E\big[\psi(X_t)e^{X_tZ_t}\mathcal K_t\big].
\end{equation}
Under $\tilde\Pp$, $X$ is a Gaussian process with continuous paths, and
$0<\mathcal K_s\le\exp(\|\ell\|_{L^1}X^*)$ with
$X^*=\sup_{s\le t}|X_s|$, which has Gaussian tails. Hence
$\tilde\E[(1+X^*)^qe^{qX^*}\sup_s\mathcal K_s^2]<\infty$ for every $q$.
Put $\nu_s(\psi)=\tilde\E[\psi(X_s)\mathcal K_s]$ for $s\le t$.

\emph{Step 2: $\nu_s$ is a multiple of a Gaussian law.} Fix $s$ and,
for $N\ge1$, let $s_j=js/N$ and
$q_N=\sum_{j<N}(\int_{s_j}^{s_{j+1}}\alpha)\,X_{s_j}^2$. The variable
$L=\int_0^s\ell_rX_r\,dr$ is the almost sure limit of the linear
combinations $\sum_{j<N}(\int_{s_j}^{s_{j+1}}\ell)X_{s_j}$, so
$(X_{s_0},\dots,X_{s_{N-1}},L,X_s)$ is a Gaussian vector. Write it as an
affine image of a standard normal vector $\mathsf g$ in some $\R^d$.
The density of $\mathsf g$ multiplied by $e^{L-q_N/2}$ is the exponential
of a quadratic polynomial in $\mathsf g$ whose quadratic part is negative
definite, so it is a positive multiple of a nondegenerate Gaussian
density, and the image measure
$\psi\mapsto\tilde\E[\psi(X_s)e^{L-q_N/2}]$ is a positive multiple of a
Gaussian law on $\R$. By continuity of the paths
$q_N\to\int_0^s\alpha X^2$ almost surely, and
$e^{L-q_N/2}\le e^{|L|}$, which is integrable. By dominated convergence
the characteristic functions converge pointwise, the total masses
converge to $\nu_s(1)>0$, and a weak limit of Gaussian laws is Gaussian
or a point mass. Hence
\[
 \nu_s=\mathsf c_s\,N(\mathsf n_s,\mathsf v_s),\qquad
 \mathsf c_s>0,\ \mathsf v_s\ge0 ,
\]
as an identity on bounded Borel functions, and by monotone convergence
on nonnegative Borel functions, hence on polynomials, which are
$\nu_s$ integrable by Step~1.

\emph{Step 3: the parameters solve the forward equations.} For
$j=0,1,2$ the product rule gives
\[
 X_s^j\mathcal K_s=X_0^j+\int_0^s\mathcal K_r\,\Theta^j_r\,dr
 +j\sqrt S\int_0^sX_r^{j-1}\mathcal K_r\,d\tilde\lfW_r ,
\]
\[
 \Theta^j_r=(\ell_rX_r-\tfrac12\alpha_rX_r^2)X_r^j+jX_r^{j-1}(-aX_r+d_r)
 +\tfrac{j(j-1)}2S\,X_r^{j-2}.
\]
By the moment bound of Step~1 the stochastic integral is a martingale
and Fubini's theorem applies. Hence $s\mapsto\nu_s(x^j)$ is absolutely
continuous with derivative
$\nu_s\big((\ell x-\tfrac12\alpha x^2)x^j+jx^{j-1}(-ax+d)
+\tfrac{j(j-1)}2Sx^{j-2}\big)$ for almost every $s$. The functions
$\mathsf c=\nu(1)$, $\mathsf n=\nu(x)/\mathsf c$ and
$\mathsf v=\nu(x^2)/\mathsf c-\mathsf n^2$ are therefore absolutely
continuous. Inserting the moments $\mathsf n$, $\mathsf n^2+\mathsf v$,
$\mathsf n^3+3\mathsf n\mathsf v$ and
$\mathsf n^4+6\mathsf n^2\mathsf v+3\mathsf v^2$ of
$N(\mathsf n,\mathsf v)$, the three identities become
\begin{align*}
 \dot{\mathsf c}/\mathsf c&=\ell\mathsf n-\tfrac12\alpha(\mathsf n^2+\mathsf v),\\
 \dot{\mathsf n}&=-a\mathsf n+d+\mathsf v(\ell-\alpha\mathsf n),\\
 \dot{\mathsf v}&=S-2a\mathsf v-\alpha\mathsf v^2,
\end{align*}
with $\mathsf c_0=1$, $\mathsf n_0=x_0$, $\mathsf v_0=v_0$. (For the
second, subtract $\mathsf n\dot{\mathsf c}/\mathsf c$ from
$-a\mathsf n+d+\ell(\mathsf n^2+\mathsf v)
-\tfrac12\alpha(\mathsf n^3+3\mathsf n\mathsf v)$; the third is the same
computation one order higher.) The right sides are polynomial in
$(\mathsf c,\mathsf n,\mathsf v)$ with integrable coefficients, so the
solution is unique. Thus $\mathsf v=\gamma$, which is positive by
Lemma~\ref{lf:L:riccati}; $\mathsf n=n^0+\Psi x_0$, since $\Psi$ solves
the homogeneous equation $\dot\Psi=-(a+\alpha\gamma)\Psi$; and
\[
 \log\mathsf c_s=\int_0^s\big(\ell\mathsf n
 -\tfrac12\alpha(\mathsf n^2+\gamma)\big)dr .
\]

\emph{Step 4: the factor $e^{X_tZ_t}$.} The identity
$\nu_t(\psi)=\mathsf c_t\int\psi\varphi_{\gamma_t}(x-\mathsf n_t)\,dx$
holds for nonnegative Borel functions, and
\[
 e^{xZ_t}\varphi_{\gamma_t}(x-\mathsf n_t)
 =e^{\mathsf n_tZ_t+\frac12\gamma_tZ_t^2}
 \varphi_{\gamma_t}(x-\mathsf n_t-\gamma_tZ_t).
\]
Insert this into \eqref{lf:eq:step1} and expand
$\mathsf n=n^0+\Psi x_0$: the terms of order zero in $x_0$ give
$C_t^0$ and the mean $M^0_t$, the terms of first order give
$x_0(\Psi_tZ_t+\int_0^t(\ell-\alpha n^0)\Psi)=x_0\cA_t$ in the exponent
and $\Psi_tx_0$ in the mean, and the term of second order is
$-\tfrac12x_0^2\int_0^t\alpha\Psi^2$.
\end{proof}

\begin{lemma}[the deterministic statistics as stochastic integrals]\label{lf:L:path}
Let $Z$ be a continuous semimartingale with $Z_0=0$ on some filtered
space, let $\alpha\ge0$ and $\varkappa$ be adapted with integrable
paths, and define $\gamma,\Psi,n^0,M^0,\cA$ path by path as above. Then
\[
 dM^0=-aM^0\,dt+\gamma\,(dZ-\varkappa\,dt-\alpha M^0\,dt),\qquad
 \cA_t=\int_0^t\Psi_s\,(dZ_s-\varkappa_s\,ds-\alpha_sM^0_s\,ds).
\]
\end{lemma}
\begin{proof}
$\gamma$ and $\Psi$ are absolutely continuous, so
$d(\gamma Z)=\gamma\,dZ+Z\dot\gamma\,dt$ and
$d(\Psi Z)=\Psi\,dZ-(a+\alpha\gamma)\Psi Z\,dt$. Hence
$dM^0=[-an^0-SZ+\gamma(aZ-\varkappa-\alpha n^0)+Z(S-2a\gamma-\alpha\gamma^2)]\,dt
+\gamma\,dZ=-a(n^0+\gamma Z)\,dt-\gamma\varkappa\,dt
-\alpha\gamma(n^0+\gamma Z)\,dt+\gamma\,dZ$, which is the first
identity. For the second,
$\int_0^t\Psi\,dZ=\Psi_tZ_t+\int_0^t(a+\alpha\gamma)\Psi Z\,ds$ and
$\alpha M^0=\alpha n^0+\alpha\gamma Z$.
\end{proof}

\section{Proof of the representation theorem}\label{lf:sec:proofrep}

This section proves Theorem~\ref{lf:T:rep}.

\subsection{A reference measure on stochastic intervals}

The response $c\mu+e$ is unbounded, so the density process of the
reference measure is not a martingale by inspection, and for general
functionals it need not be one on $[0,T]$. It is one up to the times at
which the integral $\Xi$ reaches a level.

For $n\ge1$ let
$\fs_n(y)=\inf\{t\le T:\int_0^t(|\fc|^2+|\fe|^2)(s,y)\,ds\ge n\}$,
$\inf\emptyset=\infty$, and $\sigma_n=\fs_n(Y)$. The $\sigma_n$ are
$(\F_t)$ stopping times, and by \eqref{lf:eq:int} almost surely
$\sigma_n=\infty$ for all large $n$. Put $c^n_s=c_s\mathbf 1_{s\le\sigma_n}$,
$e^n_s=e_s\mathbf 1_{s\le\sigma_n}$, $h^n_s=c^n_s\mu_s+e^n_s$ and
\[
 \mathcal Z^n_t=\exp\Big(-\int_0^th^n_s\cdot dB_s
 -\tfrac12\int_0^t|h^n_s|^2ds\Big).
\]

\begin{lemma}[martingale property]\label{lf:L:nov}
For every $n\ge1$, $\mathcal Z^n$ is a $(\G_t)$ martingale on $[0,T]$.
\end{lemma}
\begin{proof}
A positive local martingale is a supermartingale, so it suffices to
show $\E\mathcal Z^n_T=1$. Fix $R>0$ and let
$h^{n,R}=h^n\mathbf 1_{|\mu_0|\le R}$, which is predictable, with
exponential $\mathcal Z^{n,R}$. Let
$\mathsf N^*=\sup_{t\le T}|\sqrt S\int_0^te^{as}dW_s|$. The integral is
a continuous martingale with deterministic quadratic variation at most
$\mathsf q=STe^{2|a|T}$, hence a time change of a Brownian motion on
$[0,\mathsf q]$, and $\E\exp(\theta(\mathsf N^*)^2)<\infty$ for
$\theta<1/(2\mathsf q)$ by the reflection principle. On
$\{|\mu_0|\le R\}$,
$\mu^*:=\sup_{t\le T}|\mu_t|\le e^{|a|T}(R+\mathsf N^*)$. Choose
$\varepsilon>0$ with $2\varepsilon e^{2|a|T}<1/(2\mathsf q)$ (any
$\varepsilon$ if $S=0$), an integer $N\ge n/\varepsilon$, and the
stopping times
$\varrho_j=\inf\{t\le T:\Xi_t\ge j\varepsilon\}\wedge T$,
$j=0,\dots,N$, with $\varrho_N$ replaced by $T$. Since
$|h^{n}_s|^2\le2(|c_s|^2+|e_s|^2)(1+\mu_s^2)\mathbf 1_{s\le\sigma_n}$ and
$\Xi$ increases by at most $\varepsilon$ on
$(\varrho_j,\varrho_{j+1}]\cap[0,\sigma_n]$ for each $j<N$,
\[
 \tfrac12\int_{\varrho_j}^{\varrho_{j+1}}|h^{n,R}_s|^2ds
 \le\varepsilon\big(1+2e^{2|a|T}(R^2+(\mathsf N^*)^2)\big),
\]
whose exponential is integrable. By Novikov's criterion
\citep[Section~3.5]{karatzasshreve1991} applied to the integrand
$h^{n,R}\mathbf 1_{(\varrho_j,\varrho_{j+1}]}$,
$\E[\mathcal Z^{n,R}_{\varrho_{j+1}}/\mathcal Z^{n,R}_{\varrho_j}
\mid\G_{\varrho_j}]=1$ for each $j$. Multiplying these identities and
conditioning successively gives $\E\mathcal Z^{n,R}_T=1$. Now
$\mathcal Z^{n,R}_T=\mathcal Z^n_T$ on $\{|\mu_0|\le R\}$ and
$\mathcal Z^{n,R}_T=1$ on the complement, so
$\E[\mathcal Z^n_T\mathbf 1_{|\mu_0|\le R}]=\Pp(|\mu_0|\le R)$, and
monotone convergence in $R$ gives $\E\mathcal Z^n_T=1$.
\end{proof}

Define $\Q_n$ on $\G_T$ by $d\Q_n=\mathcal Z^n_T\,d\Pp$ and
\[
 Y^n_t=B_t+\int_0^th^n_s\,ds=Y_{t\wedge\sigma_n}+B_t-B_{t\wedge\sigma_n}.
\]
By Girsanov's theorem $(W,Y^n)$ is a $(\G_t)$ Brownian motion in
$\R^{1+k}$ under $\Q_n$, hence independent of $\G_0$, and the law of
$(\xi,\zeta)$ is unchanged because $\mathcal Z^n_0=1$. Thus under
$\Q_n$ the path $Y^n$ has the Wiener law $\Wm$ on $\Cs$ and is
independent of $(\xi,\zeta,W)$, and $\mu$ is a functional of
$(\xi,\zeta,W)$. The density of $\Pp$ with respect to $\Q_n$ on $\G_t$ is
\[
 \Lambda^n_t=1/\mathcal Z^n_t
 =\exp\Big(\int_0^th^n_s\cdot dY^n_s-\tfrac12\int_0^t|h^n_s|^2ds\Big),
\]
a $(\G_t)$ martingale under $\Q_n$.

\begin{lemma}[the stopped coefficients are functionals of $Y^n$]\label{lf:L:stop}
Let $n\ge1$. Almost surely $\fs_n(Y^n)=\sigma_n$, and for all $s\le T$,
$c^n_s=\fc(s,Y^n)\mathbf 1_{s\le\fs_n(Y^n)}$ and
$e^n_s=\fe(s,Y^n)\mathbf 1_{s\le\fs_n(Y^n)}$.
\end{lemma}
\begin{proof}
The paths $Y$ and $Y^n$ coincide on $[0,\sigma_n]$, and $\fc(s,y)$,
$\fe(s,y)$ and $\int_0^s(|\fc|^2+|\fe|^2)(r,y)\,dr$ depend on $y$ only
through its restriction to $[0,s]$. So the integral functional takes
the same values along $Y$ and $Y^n$ at every $s\le\sigma_n$. Along $Y$
it is $\Xi_s$, which is finite and continuous on $[0,T]$ almost surely,
is less than $n$ before $\sigma_n$ (in particular at $s=0$, since
$\Xi_0=0<n$) and equals $n$ at $\sigma_n$ when $\sigma_n\le T$.
Therefore $\fs_n(Y^n)=\sigma_n$, and the coefficients agree at every
$s\le\sigma_n$.
\end{proof}

\subsection{Gauge and freezing}

Under $\Q_n$ define the continuous processes
\[
 Z^n_t=\int_0^tc^n_s\cdot dY^n_s,\qquad
 \mathsf N^n_t=\int_0^te^n_s\cdot dY^n_s-\tfrac12\int_0^t|e^n_s|^2ds,
\]
and write $\alpha^n=|c^n|^2$, $\varkappa^n=c^n\cdot e^n$. By
Lemma~\ref{lf:L:stop} they are adapted to the filtration of the
$\Q_n$ Brownian motion $Y^n$. The processes $\mu$ and $Z^n$ are
continuous $(\G_t)$ semimartingales with zero covariation, because $W$
and $Y^n$ are independent components of one Brownian motion. The
product rule gives
$\int_0^t\mu\,dZ^n=\mu_tZ^n_t+a\int_0^tZ^n\mu\,ds-\sqrt S\int_0^tZ^n\,dW$,
and therefore
\begin{equation}\label{lf:eq:gauge}
 \Lambda^n_t=e^{\mathsf N^n_t}\exp\Big(\mu_tZ^n_t
 +\int_0^t(aZ^n_s-\varkappa^n_s)\mu_s\,ds-\sqrt S\int_0^tZ^n_s\,dW_s
 -\tfrac12\int_0^t\alpha^n_s\mu_s^2\,ds\Big).
\end{equation}
This is the multiplicative gauge transformation of the proof of
Theorem~\ref{fr1:T:reg} for the gauge field
$\phi_t(x)=x(Z^n_t-\int_0^t\varkappa^n)-\tfrac12x^2\int_0^t\alpha^n
+\mathsf N^n_t$; it needs no generalised It\^o formula because the
field is a quadratic polynomial in $x$.
The second factor in \eqref{lf:eq:gauge} is the functional
\eqref{lf:eq:G} with $X=\mu$, $\lfW=W$, $x_0=\xi$ and data
$(\alpha^n,\varkappa^n,Z^n)$.

\emph{Freezing.} There are measurable maps from $\Cs$ that give
$(c^n,e^n,Z^n,\mathsf N^n)$ as functionals of $Y^n$, $\Q_n$ almost
surely. The stochastic integral $\int_0^tZ^n_s\,dW_s$ is the limit in
probability, and along a subsequence almost surely, of Riemann sums
$\sum_jZ^n_{s_j}(W_{s_{j+1}}-W_{s_j})$, which are jointly measurable in
$(Y^n,W)$. By Fubini's theorem on the product of $\Wm$ and the law of
$(\xi,\zeta,W)$, for $\Wm$ almost every $y$ the sums converge almost
surely with $y$ fixed, and their limit is then the Wiener integral of
the continuous function $Z^n(y)$ \citep[see also][]{strickeryor1978}.
Hence, for $\Wm$ almost every $y$ and every $x_0$, the second factor of
\eqref{lf:eq:gauge} with $Y^n=y$ and $\xi=x_0$ held fixed is the
variable $\mathcal U_t$ of Section~\ref{lf:sec:fk}, and
Lemma~\ref{lf:L:fk} evaluates its expectation over $(\zeta,W)$.

\subsection{Bayes formula}

Fix $t\le T$, bounded Borel functions $\psi,\chi$ on $\R$, and a bounded
$\Cs_t$-measurable $\Phi$ on $\Cs$. On $\{t\le\sigma_n\}$,
$\Phi(Y)=\Phi(Y^n)$, and $\{t\le\sigma_n\}=\{t\le\fs_n(Y^n)\}$ up to a
null set by Lemma~\ref{lf:L:stop}. Since $\Lambda^n$ is a $\Q_n$
martingale and the other factors are $\G_t$-measurable,
\begin{align}
 \E_\Pp\big[\psi(\mu_t)\chi(\xi)\Phi(Y)\mathbf 1_{t\le\sigma_n}\big]
 &=\E_{\Q_n}\big[\Lambda^n_t\,\psi(\mu_t)\chi(\xi)\Phi(Y^n)
 \mathbf 1_{t\le\fs_n(Y^n)}\big]\notag\\
 &=\int\Wm(dy)\,\Phi(y)\mathbf 1_{t\le\fs_n(y)}\,e^{\mathsf N^n_t(y)}C^{0}_t(y)
 \,D_t(y)\,\Pi_t(y)(\chi\otimes\psi),\label{lf:eq:bayes}
\end{align}
where the second line uses independence, Fubini's theorem and
Lemma~\ref{lf:L:fk} with $x_0=\xi$ integrated against $\Gamma_0$:
\begin{align*}
 D_t&=\int e^{\xi\cA_t-\frac12\xi^2\cB_t}\Gamma_0(d\xi),\\
 \Pi_t(\chi\otimes\psi)&=\frac1{D_t}\int\chi(\xi)e^{\xi\cA_t-\frac12\xi^2\cB_t}
 \int\psi(x)\varphi_{\gamma_t}(x-M^0_t-\Psi_t\xi)\,dx\,\Gamma_0(d\xi),
\end{align*}
with $(\gamma,\Psi,M^0,\cA,\cB,C^0)$ the quantities of
Section~\ref{lf:sec:fk} for the data $(\alpha^n,\varkappa^n,Z^n)(y)$.
The functional $y\mapsto\Pi_t(y)(\chi\otimes\psi)$ is bounded and
measurable with respect to $\Cs_t$ completed under $\Wm$. The second
line of \eqref{lf:eq:bayes} therefore holds with $\Phi$ replaced by
$\Phi\cdot\Pi_t(\cdot)(\chi\otimes\psi)$. Apply it in this form with
$\psi=\chi=1$. The right side is the same as in \eqref{lf:eq:bayes}.
Hence
\begin{equation}\label{lf:eq:proj}
 \E_\Pp\big[\psi(\mu_t)\chi(\xi)\Phi(Y)\mathbf 1_{t\le\sigma_n}\big]
 =\E_\Pp\big[\Pi_t(Y^n)(\chi\otimes\psi)\,\Phi(Y)\mathbf 1_{t\le\sigma_n}\big].
\end{equation}

\emph{Identification.} By Lemma~\ref{lf:L:path} applied under $\Q_n$
with $Z=Z^n$, $dZ^n-\varkappa^n\,dt-\alpha^nM^0\,dt
=c^n\cdot(dY^n-(c^nM^0+e^n)\,dt)$, so $M^0(Y^n)$ solves the equation of
$m^0$ in Definition~\ref{lf:D:stat} with $(c^n,e^n,Y^n)$ in place of
$(c,e,Y)$, and $\cA(Y^n)$ is the corresponding integral. Linear
equations have unique solutions, stochastic integrals are unchanged
under the equivalent measure $\Pp$, and on $[0,\sigma_n]$ the
integrands and integrators coincide with the unstopped ones. The
variance $\gamma$, and with it $\Psi$ and $\cB$, are path functionals of
$\alpha$ on $[0,t]$. Therefore, on $\{t\le\sigma_n\}$,
$\Pi_t(Y^n)(\chi\otimes\psi)$ equals almost surely
\[
 \hat\Pi_t(\chi\otimes\psi):=\int\chi(\xi)\int\psi(x)
 \varphi_{\gamma_t}(x-m^\xi_t)\,dx\,w_t(d\xi),
\]
formed from the statistics of Definition~\ref{lf:D:stat}. The variable
$\Pi_t(\cdot)(\chi\otimes\psi)$ is measurable with respect to $\Cs_t$
completed under $\Wm$, the law of $Y^n$ under $\Pp$ is equivalent to
$\Wm$, and $Y^n=Y$ on $[0,t]$ when $t\le\sigma_n$; hence
$\hat\Pi_t(\chi\otimes\psi)\mathbf 1_{t\le\sigma_n}$ is, up to a null
set, a $\Cs_t$-measurable function of $Y$, and so is its limit
$\hat\Pi_t(\chi\otimes\psi)$. Letting $n\to\infty$ in \eqref{lf:eq:proj},
\[
 \E\big[\psi(\mu_t)\chi(\xi)\Phi(Y)\big]
 =\E\big[\hat\Pi_t(\chi\otimes\psi)\Phi(Y)\big]
\]
for every bounded $\Cs_t$-measurable $\Phi$. So
$\hat\Pi_t(\chi\otimes\psi)$ is the conditional expectation of
$\psi(\mu_t)\chi(\xi)$ given $\F_t^0:=\sigma(Y_s:s\le t)$ completed by
the null sets.

\emph{Right continuity.} $\F_t=\bigcap_{s>t}\F^0_s$. Let $\psi,\chi$ be
bounded and continuous. By backward martingale convergence,
$\E[\psi(\mu_t)\chi(\xi)\mid\F^0_s]\to\E[\psi(\mu_t)\chi(\xi)\mid\F_t]$
in $L^1$ as $s\downarrow t$. Also
$\E|\E[\psi(\mu_t)\chi(\xi)\mid\F_s^0]-\hat\Pi_s(\chi\otimes\psi)|
\le\|\chi\|_\infty\E|\psi(\mu_t)-\psi(\mu_s)|\to0$, and
$\hat\Pi_s(\chi\otimes\psi)\to\hat\Pi_t(\chi\otimes\psi)$ boundedly by
the continuity of the statistics. Hence
$\E[\psi(\mu_t)\chi(\xi)\mid\F_t]=\hat\Pi_t(\chi\otimes\psi)$, and a
monotone class argument extends this to bounded Borel functions of
$(\xi,\mu_t)$. This is (i). The formulas for the mean and the variance
follow because $\mu_t$ is square integrable.

\subsection{The innovation process}

By (i), $\E[\mu_r-m_r\mid\F_r]=0$, and
$\bar B_t=B_t+\int_0^tc_r(\mu_r-m_r)\,dr$. By the Cauchy--Schwarz
inequality
\[
 \E\int_0^{T\wedge\sigma_n}|c_r||\mu_r-m_r|\,dr
 \le\sqrt n\,\Big(\E\int_0^T(\mu_r-m_r)^2dr\Big)^{1/2}<\infty .
\]
For $s<t$ and $\Theta\in\F_s$, the variable
$\mathbf 1_\Theta\mathbf 1_{r\le\sigma_n}c_r$ is $\F_r$-measurable for
$r\ge s$, so
\[
 \E\big[\mathbf 1_\Theta(\bar B_{t\wedge\sigma_n}-\bar B_{s\wedge\sigma_n})\big]
 =\E\big[\mathbf 1_\Theta(B_{t\wedge\sigma_n}-B_{s\wedge\sigma_n})\big]
 +\int_s^t\E\big[\mathbf 1_\Theta\mathbf 1_{r\le\sigma_n}c_r(\mu_r-m_r)\big]dr=0,
\]
the first term because $B$ is a $(\G_t)$ martingale and
$\F_s\subseteq\G_s$, the second by conditioning on $\F_r$ (truncate
$c_r$ and pass to the limit by dominated convergence). Thus $\bar B$
is a continuous $(\F_t)$ local martingale with the quadratic covariation
of $B$, and by L\'evy's characterisation it is an $(\F_t)$ Brownian
motion. This is (ii), and Theorem~\ref{lf:T:rep} is proved. \qed

\section{Proofs of the regularity theorems}\label{lf:sec:proofreg}

\subsection{From the convolution structure to the clauses}

Lemma~\ref{fr:lem:verify} derives the clauses from the convolution
structure when the variance is deterministic and the loading constant.
The same argument works for a random variance and a random loading once
both are controlled by the localisers. It uses
Lemma~\ref{fr:lem:conv} with $\varepsilon=\tfrac18$, for a probability
measure $\Gamma$ with $G=\int m^2\Gamma(dm)<\infty$, a variance
$v\in[v_-,v_+]\subset(0,\infty)$, $f=\Gamma*\varphi_v$ and
$\tilde f=\Gamma*\varphi_{2v}$; its constants depend only on $v_-$ and
$v_+$. In this form parts (d) and (e) of that lemma read
$(1+|\log f|)|f^{(j)}|\le C\tilde f^{7/8}$ for $j=0,1,2$ and
$\int(1+|x|)^r\tilde f^{7/8}dx\le C_r(1+G)^{7/8}$ for $0\le r<13/8$.

\begin{lemma}[random variance and loading]\label{lf:L:verify}
Let $f_t=\Gamma_t*\varphi_{\gamma_t}$ be a version of the conditional
density, jointly continuous in $(t,x)$, with adapted continuous
$\gamma$, and put $G_t=\int m^2\Gamma_t(dm)$. Assume that $\bar B$ is an
$(\F_t)$ Brownian motion, that for every $x$
\begin{equation}\label{lf:eq:pointwise}
 f_t(x)=f_0(x)+\int_0^tL^*f_s(x)\,ds
 +\int_0^tf_s(x)\,u_s(x)\cdot d\bar B_s,\qquad u_s(x)=c_s(x-m_s),
\end{equation}
and that there are stopping times $\tau_n\uparrow\infty$ and constants
$C_n$ with
\[
 C_n^{-1}\le\gamma_t\le C_n,\qquad G_t\le C_n\quad\text{on }[0,\tau_n),
 \qquad\int_0^{T\wedge\tau_n}|c_t|^2dt\le C_n .
\]
Then \textup{(R1)--(R7)} hold on $[0,T]$ with the localisers $\tau_n$.
\end{lemma}
\begin{proof}
On $[0,\tau_n)$ Lemma~\ref{fr:lem:conv} applies to $f_t$ with
$v_-=C_n^{-1}$, $v_+=C_n$ and $G\le C_n$; write $C_n$ also for the
resulting constants. Bounds on $[0,\tau_n)$ suffice for the integrals in
time over $[0,T\wedge\tau_n]$. Note $m_t^2\le G_t$.

(R1) is the hypothesis. (R2): Lemma~\ref{fr:lem:conv}(f), and
$\int f|\log f|\le C_n\int\tilde f^{7/8}<\infty$ by (d) and (e).
(R3): smoothness and positivity are in (a), continuity in time is
assumed, and $u_t$ and $L^*f_t(x)$ are measurable functionals of
adapted fields, with $c$ predictable.
(R4): $|f_t\log f_t|\le C_nf_t^{7/8}\le C_n(1+x^2)^{-7/8}$ on
$[0,\tau_n)$ by (d) and (c), an integrable bound independent of $t$;
dominated convergence gives continuity of $H$ on $[0,\tau_n)$, hence on
$[0,T]$.
(R5): each of $|a|f$, $|a||x||f'|$ and $\tfrac S2|f''|$, multiplied by
$1+|\log f|$, is at most $C_n(1+|x|)\tilde f^{7/8}$, with integral at
most $C_n$ by (e). The second integrand is
$\int f_t|u_t|^2=|c_t|^2V_t\le2C_n|c_t|^2$, which is integrable on
$[0,T\wedge\tau_n]$ by the last hypothesis.
(R6): on $[0,\tau_n)$, $|u_t(x)|\le C_n|c_t|(1+|x|)$,
$(1+|\log f_t|)f_t\le C_nf_t^{7/8}$ by (d) and
$f_t^{3/4}\le C_n(1+|x|)^{-3/2}$ by (c), so
\[
 \big[(1+|\log f_t|)f_t|u_t|\big]^2\le C_n|c_t|^2(1+|x|)^{1/2}f_t(x).
\]
With $q(x)=\E\int_0^{T\wedge\tau_n}|c_t|^2f_t(x)\,dt$ the quantity in
(R6) is at most
\[
 C_n\int(1+|x|)^{1/4}q(x)^{1/2}dx\le C_n\Big(\int(1+|x|)^2q\Big)^{1/2}
 \Big(\int(1+|x|)^{-3/2}dx\Big)^{1/2},
\]
and by Tonelli's theorem
$\int(1+|x|)^2q\le\E\int_0^{T\wedge\tau_n}|c_t|^2\,2(1+\gamma_t+G_t)\,dt
\le C_n$.
(R7): the boundary terms are the limits at $\pm\infty$ of $f$, $xf$,
$xf\log f$, $f'$, $f'\log f$ and $f\log f$, which vanish by (g); the
drift term $\int|ax||f'|$, the Fisher term $J$ and
$\int|(f\log f)'|=\int|1+\log f||f'|$ are finite by (d), (e) and (f).
There is no jump term.
\end{proof}

\subsection{Proof of the regular filter theorem}

This subsection proves Theorem~\ref{lf:T:reg}.

\emph{Smoothness in the statistics.} For $(\cA,\cB)\in\R\times
(-\delta/2,\infty)$ and $\gamma>0$, $\Psi>0$, $m^0,x\in\R$ put
\[
 D(\cA,\cB)=\int e^{\xi\cA-\frac12\xi^2\cB}\Gamma_0(d\xi),\qquad
 \mathsf F(\cA,\cB,\gamma,m^0,\Psi;x)
 =\int e^{\xi\cA-\frac12\xi^2\cB}\varphi_\gamma(x-m^0-\Psi\xi)\,\Gamma_0(d\xi).
\]
Since $e^{\xi\cA-\frac12\xi^2\cB}\le e^{\cA^2/\delta}e^{\delta\xi^2/2}$ on
this domain and $\int|\xi|^je^{\delta\xi^2/2}\Gamma_0(d\xi)<\infty$ for
all $j$, both functions are smooth and may be differentiated under the
integral, and so may $f_t(x)=\mathsf F/D$ evaluated at the statistics.
Joint continuity of $f,f',f''$ in $(t,x)$ follows from the continuity
of the statistics.

\emph{The equation at each point.} By Theorem~\ref{lf:T:rep},
$dY=(cm+e)\,dt+d\bar B$ with $\bar B$ an $(\F_t)$ Brownian motion. In
terms of $\bar B$, using $m-m^0=\Psi\hat\xi$,
\[
 d\cA=\Psi c\cdot d\bar B+\Psi^2\alpha\hat\xi\,dt,\qquad
 dm^\xi=\big[-am^\xi+\gamma\alpha(m-m^\xi)\big]dt+\gamma c\cdot d\bar B .
\]
Fix $\xi$ and $x$ and let
$\lambda^\xi_t=e^{\xi\cA_t-\frac12\xi^2\cB_t}/D(\cA_t,\cB_t)$ and
$\varphi=\varphi_{\gamma_t}(x-m_t^\xi)$. It\^o's formula gives
$d e^{\xi\cA-\frac12\xi^2\cB}=e^{\xi\cA-\frac12\xi^2\cB}
(\xi\Psi c\cdot d\bar B+\xi\hat\xi\Psi^2\alpha\,dt)$, and integrating
over $\Gamma_0$, $dD=D(\hat\xi\Psi c\cdot d\bar B+\hat\xi^2\Psi^2\alpha\,dt)$.
The quotient rule gives
\[
 d\lambda^\xi=\lambda^\xi(\xi-\hat\xi)\Psi c\cdot d\bar B
 =\lambda^\xi(m^\xi-m)\,c\cdot d\bar B .
\]
Since $\partial_m\varphi=-\varphi'$, $\partial_m^2\varphi=\varphi''$,
$\partial_\gamma\varphi=\tfrac12\varphi''$ and
$\dot\gamma+\alpha\gamma^2=S-2a\gamma$,
\[
 d\varphi=\big\{-\varphi'[-am^\xi+\gamma\alpha(m-m^\xi)]
 +\tfrac12(S-2a\gamma)\varphi''\big\}dt+(x-m^\xi)\varphi\,c\cdot d\bar B,
\]
where $-\gamma\varphi'=(x-m^\xi)\varphi$ was used in the last term. The
covariation of $\lambda^\xi$ and $\varphi$ has density
$\lambda^\xi(m^\xi-m)(x-m^\xi)\varphi\,\alpha
=\lambda^\xi\gamma\alpha(m-m^\xi)\varphi'$, which cancels the second
drift term. With $am^\xi\varphi'-a\gamma\varphi''=(ax\varphi)'$ this
leaves
\[
 d(\lambda^\xi\varphi)=L^*(\lambda^\xi\varphi)\,dt
 +\lambda^\xi\varphi\,(x-m)\,c\cdot d\bar B .
\]
It\^o's formula for the smooth function $\mathsf F/D$ of the five
continuous semimartingales is linear in the function, and the
derivatives of $\mathsf F/D$ are the $\Gamma_0$ integrals of those of
the integrand. Hence the drift and diffusion coefficients of $f_t(x)$
are the $\Gamma_0$ integrals of the coefficients just computed, which
is \eqref{lf:eq:pointwise}.

\emph{Localisers.} Let $n\ge1$. Since $\Xi_0=\cA_0=m^0_0=0$, one has
$\tau_n>0$. On $[0,\tau_n)$, $\Xi_t<n$, so
$\int_0^{T\wedge\tau_n}|c|^2\le n$, and by Lemma~\ref{lf:L:riccati}
$v_0e^{-2a^+T-v_+n}\le\gamma_t\le v_+$, $\Psi_t\le e^{|a|T}$ and
$\cB_t\le e^{2|a|T}n$. Choose $R_0$ with
$\Gamma_0([-R_0,R_0])\ge\tfrac12$. Then, with $|\cA_t|<n$,
\[
 \int\xi^2w_t(d\xi)\le
 \frac{e^{n^2/(2\delta)}\int\xi^2e^{\delta\xi^2/2}\Gamma_0(d\xi)}
 {\tfrac12\exp(-R_0n-\tfrac12R_0^2e^{2|a|T}n)}=:C_n',
\]
and $G_t=\int(m^0_t+\Psi_t\xi)^2w_t(d\xi)\le2n^2+2e^{2|a|T}C_n'$. The
processes in the definition of $\tau_n$ are continuous and adapted, so
$\tau_n\uparrow\infty$. Lemma~\ref{lf:L:verify} applies and gives
\textup{(R1)--(R7)}. The balance \eqref{lf:eq:bal} is then the entropy
balance theorem of Chapter~\ref{ch:mechanism-fragility}, with
$\operatorname{div}b=-a$ and no jump term, and $J\ge1/V$ is part of
that theorem; $J\le1/\gamma$ is Lemma~\ref{fr:lem:conv}(f). The proof of
the Ville inequality in Chapter~\ref{ch:mechanism-fragility} uses only
the balance and the local square integrability of $g$, which holds
because $|g_t|\le C_n|c_t|$ on $[0,\tau_n)$ by
Lemma~\ref{fr:lem:conv}(d) and (e). With
$P_t^-=-a+\tfrac S2V_t^{-1}$ and
$\langle M\rangle_\tau=\int_0^\tau|g_t|^2dt$ it reads
\eqref{lf:eq:ville}. \qed

\subsection{Proof of the balance in expectation}

This subsection proves Theorem~\ref{lf:T:exp}. On $[0,\tau_n)$,
$|g_t|\le|c_t|\int f|\log f||x-m_t|\le C_n|c_t|$, so
$\int_0^{T\wedge\tau_n}|g|^2\le C_n$ and the stopped process
$M^{\tau_n}$ is a square-integrable martingale. For a stopping time
$\sigma\le T$,
\begin{equation}\label{lf:eq:stopped}
 \E H_{\sigma\wedge\tau_n}-\E H_0+\E\int_0^{\sigma\wedge\tau_n}I_r\,dr
 =\E\int_0^{\sigma\wedge\tau_n}P_r\,dr .
\end{equation}
\emph{Bounds on the entropy.} By Lemma~\ref{fr:lem:conv}(a), (f) and the
Gaussian maximum of entropy,
$\tfrac12\log(2\pi\gamma_t)\le H_t\le\tfrac12\log(2\pi e(v_++G_t))$,
and by Lemma~\ref{lf:L:riccati}
$\log\gamma_t\ge\log v_0-2a^+T-v_+\int_0^T|c|^2$. Hence
\[
 |H_t|\le C\Big(1+\int_0^T|c_s|^2ds\Big)+\tfrac12\log(1+G_t).
\]
By Theorem~\ref{lf:T:rep}(i), for each $t$ almost surely
$G_t=\E[(m^\xi_t)^2\mid\F_t]$ with
$m^\xi_t=\E[\mu_t\mid\F_t\vee\sigma(\xi)]$, so
$G_t\le\E[\mu_t^2\mid\F_t]\le\bar G_t$, where $\bar G$ is a c\`adl\`ag
version of the martingale $\E[\sup_{s\le T}\mu_s^2\mid\F_t]$. Since $G$
is continuous and $\bar G$ is right continuous, $G_t\le\bar G_t$ for
all $t\le T$ at once, and $\E\bar G_\sigma=\E\sup_{s\le T}\mu_s^2<\infty$
for every stopping time $\sigma\le T$ by optional stopping. As
$\log(1+z)\le\sqrt z$, the variables
$\log(1+G_{\sigma\wedge\tau_n})$ are bounded in $L^2$. Together with
\eqref{lf:eq:E}, which makes $\int_0^T|c|^2$ integrable, the family
$H_{\sigma\wedge\tau_n}$, $n\ge1$, is uniformly integrable, and it
converges almost surely to $H_\sigma$. By Doob's maximal inequality
for the nonnegative martingale $\bar G$,
$\Pp(\sup_{t\le T}\bar G_t\ge\lambda)\le\E\bar G_T/\lambda$, so
\[
 \E\sup_{t\le T}\log(1+G_t)\le\int_0^\infty
 \min\Big\{1,\frac{\E\bar G_T}{e^u-1}\Big\}\,du<\infty,
\]
and $\E\sup_{t\le T}|H_t|<\infty$.

\emph{Passage to the limit.} In \eqref{lf:eq:stopped},
$\int_0^{\sigma\wedge\tau_n}I\uparrow\int_0^\sigma I$ with finite
expectation by \eqref{lf:eq:E}, and $P_r+a=\tfrac S2J_r\ge0$, so
monotone convergence applies on the right. The limit identity at
$\sigma$ has all terms finite. Therefore $M_\sigma$ is integrable with
mean zero for every stopping time $\sigma\le T$, which makes $M$ a
martingale; $\sigma=t$ gives the identity in expectation and
$\sigma=T$ gives $\tfrac S2\E\int_0^TJ<\infty$. \qed

\subsection{Proofs of the corollaries and of the closed loop}

\begin{proof}[Proof of Corollary~\ref{lf:C:gauss}]
For $\Gamma_0=\delta_{x_0}$, $w_t=\delta_{x_0}$ and
$f_t=\varphi_{\gamma_t}(\cdot-m_t)$ with $m=m^0+\Psi x_0$, which solves
the stated equation because $c\cdot d\bar B^0-\alpha(m-m^0)\,dt
=c\cdot d\bar B$. The entropy, the Fisher information and $I$ are those
of a Gaussian density, and $g_t=0$ because $f_t\log f_t$ is even and
$u_t$ is odd about $m_t$. Dividing \eqref{lf:eq:riccati} by $2\gamma_t$
and integrating gives
$\tfrac12\log\gamma_t-\tfrac12\log v_0+\tfrac12\int_0^t\alpha\gamma
=-at+\tfrac S2\int_0^t\gamma^{-1}$ on every path on which $\alpha$ is
integrable. Rearranged,
\[
 \frac S2\int_0^t\gamma_r^{-1}dr-H_t=\int_0^tI_r\,dr+at-H_0 ,
\]
and both terms on the left are bounded below by constants, since
$H_t\le\tfrac12\log(2\pi ev_+)$. If $\E\int_0^TI<\infty$, the right side
is integrable, so each term on the left is, and the expectation form
holds with finite terms. The converse is immediate from the same
identity.
\end{proof}

\begin{proof}[Proof of Corollary~\ref{lf:C:bdd}]
$\E\int_0^T|c|^2(1+V)\le\bar\kappa\int_0^T(1+\E\mu_t^2)\,dt<\infty$,
since $\E V_t\le\E\mu_t^2$. So \eqref{lf:eq:E} holds, and
$2I_t=|c_t|^2V_t\le\bar\kappa V_t$. By Theorem~\ref{lf:T:exp}, $M$ is a
martingale on $[0,T]$, so the stopped martingale $M_{t\wedge\tau}$ is
uniformly integrable for $\tau\le T$, and $H_\tau$, $\int_0^\tau I$
and $\int_0^\tau V$ are integrable. Also
$J_t\le\gamma_t^{-1}\le v_0^{-1}\exp(2a^+T+v_+\bar\kappa T)$ by
Lemma~\ref{lf:L:riccati}, so $\int_0^\tau J$ is bounded. These are the
hypotheses of the expectation form of the Ville inequality and of the
stopped scalar noise floor, with $b(x)=-ax$, $\Sigma=S$ and
$\bar K=0$.
\end{proof}

\begin{proof}[Proof of Proposition~\ref{lf:P:loop}]
(i) With $p=m$ the flow component of $c_tm_t+e_t$ is
$(\ld_t/\sigma_z)(m_t-p_t)=0$, so the flow component of
$\bar B=Y-\int_0^\cdot(c_sm_s+e_s)\,ds$ is the flow component of $Y$,
which is $Q/\sigma_z$. It is a Brownian motion of $(\F_t)$ by
Theorem~\ref{lf:T:rep}(ii), and the equation for $\gamma$ is
\eqref{lf:eq:riccati} with $\alpha=|c|^2$.

(ii) Take $k=1$ first and write $\fc$ for $\fc^Q$. Let
$(\Omega,\G,(\G_t)_{t\le T},\Q)$ satisfy the usual conditions and carry
a $\G_0$-measurable $\zeta\sim N(0,v_0)$ and a $(\G_t)$ Brownian motion
$(W,Y)$ in $\R^2$. Let $\mu$ be the state of
Assumption~\ref{lf:A:state} with $\xi=x_0$, let $(\F_t)$ be the usual
augmentation of the filtration of $Y$, put $c_t=\fc(t,Y)$, let $\gamma$
solve \eqref{lf:eq:riccati} with $\alpha=c^2$ path by path, and let
$\tilde m$ be the solution of
\[
 d\tilde m_t=-a\tilde m_t\,dt+\gamma_tc_t\,dY_t,\qquad\tilde m_0=x_0,
\]
that is $\tilde m_t=e^{-at}(x_0+\mathsf N_t)$ with
$\mathsf N_t=\int_0^te^{as}\gamma_sc_s\,dY_s$. Since
$0<\gamma\le v_+$ and $|c|\le K$, $\mathsf N$ is a continuous
$(\F_t)$ martingale with quadratic variation at most
$Te^{2|a|T}v_+^2K^2$, hence a time change of a Brownian motion on a
bounded interval, and $\sup_{t\le T}|\mathsf N_t|$ has Gaussian tails.
So does $\sup_{t\le T}|\mu_t|$, as in the proof of
Lemma~\ref{lf:L:nov}. Hence there is $\theta_0>0$ with
$\E_\Q\exp(\theta_0\sup_{t\le T}(\mu_t-\tilde m_t)^2)<\infty$. Put
$h=c(\mu-\tilde m)$ and
$\Lambda_t=\exp\{\int_0^th_s\,dY_s-\tfrac12\int_0^th_s^2\,ds\}$. On an
interval of length at most $2\theta_0/K^2$ the integral of
$\tfrac12h^2$ is at most $\theta_0\sup_{t\le T}(\mu_t-\tilde m_t)^2$,
so Novikov's criterion on a partition of $[0,T]$ into such intervals
\citep[Section~3.5]{karatzasshreve1991} shows that $\Lambda$ is a
$\Q$ martingale. Let $d\Pp=\Lambda_T\,d\Q$. By Girsanov's theorem
$(W,B)$ with $B=Y-\int_0^\cdot h_s\,ds$ is a $(\G_t)$ Brownian motion
under $\Pp$, and the law of $\zeta$ is unchanged because
$\Lambda_0=1$. Thus Assumption~\ref{lf:A:state} holds under $\Pp$ with
$\xi=x_0$, and
\[
 dY_t=(c_t\mu_t+e_t)\,dt+dB_t,\qquad e_t=-c_t\tilde m_t .
\]
The process $\tilde m$ is continuous and $(\F_t)$ adapted, so $e$ is
$(\F_t)$ predictable; the filtration $(\F_t)$ is the same under the
equivalent measures $\Q$ and $\Pp$. By the reduction quoted in
Remark~\ref{lf:R:loop} there is a predictable $\fe$ on
$[0,T]\times\Cs$ with $e_t=\fe(t,Y)$ for all $t\in(0,T]$ almost surely,
and the value at $t=0$ does not affect \eqref{lf:eq:obs}. Condition
\eqref{lf:eq:int} holds because
$\Xi_T\le K^2T(1+\sup_{t\le T}\tilde m_t^2)<\infty$. So
Assumption~\ref{lf:A:obs} holds, and Theorem~\ref{lf:T:rep} and
Corollary~\ref{lf:C:gauss} apply: the conditional mean satisfies
$dm=-am\,dt+\gamma c\,d\bar B$ with
$d\bar B=dY-c(m-\tilde m)\,dt$ and the same $\gamma$, hence
\[
 d(m_t-\tilde m_t)=-(a+\gamma_tc_t^2)(m_t-\tilde m_t)\,dt,\qquad
 m_0-\tilde m_0=0 .
\]
This homogeneous linear equation has only the zero solution, so
$\tilde m=m$ and $e=-cm$.

For $k=2$ take a $(\G_t)$ Brownian motion $(W,D,Y)$ in $\R^3$ under
$\Q$, $(\F_t)$ generated by $(D,Y)$, $\alpha=\rho+c^2$,
\[
 d\tilde m_t=-a\tilde m_t\,dt+\gamma_t\big[\sqrt\rho\,
 (dD_t-\sqrt\rho\,\tilde m_t\,dt)+c_t\,dY_t\big],\qquad\tilde m_0=x_0,
\]
and $h=(\sqrt\rho\,\mu,c(\mu-\tilde m))$. Here
$\tilde m_t=\Phi_t(x_0+\int_0^t\Phi_s^{-1}\gamma_s
(\sqrt\rho\,dD_s+c_s\,dY_s))$ with
$\Phi_t=\exp(-\int_0^t(a+\rho\gamma_s)\,ds)$, which is bounded above
and below by positive constants, so $\sup_{t\le T}|\tilde m_t|$ and
$\sup_{t\le T}|\mu_t|$ both have Gaussian tails; since
$|h|^2=\rho\mu^2+c^2(\mu-\tilde m)^2\le(\rho+2K^2)\mu^2+2K^2\tilde m^2$,
there is $\theta_0>0$ with
$\E_\Q\exp(\theta_0\sup_{t\le T}|h_t|^2)<\infty$, and partitioning
$[0,T]$ into subintervals of length at most $2\theta_0$ completes the
iterated Novikov step as for $k=1$. Under $\Pp$ the observation \eqref{lf:eq:obs} holds with
$e=(0,-c\tilde m)$, and
$d(m-\tilde m)=-(a+\gamma\alpha)(m-\tilde m)\,dt$.
\end{proof}

\section{Scope of the appendix after the linear case}\label{lf:sec:scope}

\begin{remark}[what is discharged and what remains]\label{lf:R:scope}
Remark~\ref{fr:rem:scope} and Remark~\ref{fr1:R:scope6} concern filter
regularity for a history-dependent loading of the linear response
$\mathsf x=\ld_t(\mu-p)$. For a scalar linear state with $S\ge0$ and an
initial law $\Gamma_0*N(0,v_0)$ with $v_0>0$ and $\Gamma_0$ of Gaussian
tails, it is a theorem (Theorems~\ref{lf:T:rep}, \ref{lf:T:reg}
and~\ref{lf:T:exp}), for one or several channels, for loadings and
intercepts that are square integrable in time on almost every path,
and in the weak formulation, so that the loading and the price may be
functionals of the order flow that they generate. The proof uses three
structural facts: the state is linear, the response is affine in the
state with public coefficients, and the initial law has a Gaussian
factor.

The following are not covered.
\begin{enumerate}[label=(\roman*)]
\item Mixing laws $\Gamma_0$ with a finite second moment only, which
 Section~\ref{sec:filter-regularity} allows for constant loadings. The
 Gaussian tails are used for the continuity of the statistics in $t$
 and for the pointwise equation near the first time at which $\cB$
 becomes positive: there $\cA^2/\cB$ is unbounded by the law of the
 iterated logarithm, and the weights are not twice differentiable in
 $\cA$ uniformly. A truncation of $\Gamma_0$ is the natural route; it
 is not carried out here.
\item Initial laws without a Gaussian factor ($v_0=0$). If $S>0$ the
 variance $\gamma_t$ is positive for $t>0$, and the clauses on
 $[t_0,T]$ for $t_0>0$ are a natural conjecture; this is not proved
 here. If $S=0$ and $v_0=0$ a density need not exist.
\item A state drift with a bounded nonlinear part, and a channel that
 is the sum of a linear and a bounded nonlinear part. The filter is
 then not conditionally Gaussian. The gauge field of
 Definition~\ref{fr1:D:gauge} has a derivative that is linear in $x$
 with a path-dependent coefficient, and the Ornstein--Uhlenbeck kernel
 of Lemma~\ref{fr1:L:kernel} would have to be replaced by the kernel of
 the Riccati flow of Lemma~\ref{lf:L:fk}. This combination is open.
\item Jumps in the state together with a history-dependent loading.
 Conditionally on the jump path the filter is again Gaussian with the
 same variance $\gamma_t$, so an extension to compound Poisson jumps of
 finite variance as in Theorem~\ref{fr:thm:jump} is expected; the
 filtering equation at each point would have to be derived again, and
 this is not done here. Jumps together with a nonlinear channel are
 covered by no result of this monograph.
\item Loadings that depend on private information other than the
 current state, and loadings for which \eqref{lf:eq:int} fails.
\item Existence of the closed loop with the Bayesian price when the
 loading is unbounded or the prior is not Gaussian
 (Remark~\ref{lf:R:loop}).
\item The vector state. The scalar variance becomes the solution of a
 matrix Riccati equation driven by $c_tc_t^\top$; the steps are the
 same but are not written out.
\end{enumerate}
\end{remark}

\begin{remark}[numerical checks]\label{lf:R:num}
Three numerical checks in the companion repository accompany these
sections. They are consistency checks of the identities and not
evidence for the analytic clauses. (1) The algebra of
Lemma~\ref{lf:L:fk}, Step~3, of Lemma~\ref{lf:L:path} and of the
pointwise equation was verified symbolically. (2) Lemma~\ref{lf:L:fk}
was compared with exact Gaussian linear algebra for the Euler
discretisation of \eqref{lf:eq:G}, with a sampled Brownian path as $Z$
and an unbounded integrable $\alpha$; the six quantities
$(\gamma_t,M^0_t,\Psi_t,\log C^0_t,\cA_t,\cB_t)$ agree to
$3\times10^{-4}$ at $3200$ steps. (3) The filter was simulated with a
two-point $\Gamma_0$, once with the bounded loading
$1+0.8\tanh(2Y_t)$ and the Bayesian price, once with the unbounded
loading $1+|Y_t|+\tfrac12\max_{s\le t}|Y_s|$ and a linear price rule.
On $4\times10^5$ paths in each case, twenty conditional moment
identities implied by Theorem~\ref{lf:T:rep} hold within Monte Carlo
error (largest standardised deviation $1.9$ and $1.2$), the residual
$(\mu_T-m^\xi_T)/\sqrt{\gamma_T}$ has variance $1.00$ and fourth moment
$3.00$ and $3.02$ and is uncorrelated with the observations, and on six
paths the largest residual of \eqref{lf:eq:bal} falls from
$2\times10^{-2}$ and $5\times10^{-2}$ to $2.4\times10^{-3}$ as the time
step is refined by a factor $64$.
\end{remark}
\par\endgroup

\chapter{Supplementary results}\label{app:supplement}

% ===== module ha =====
\begingroup
\providecommand{\E}{}\renewcommand{\E}{\mathbb{E}}
\providecommand{\R}{}\renewcommand{\R}{\mathbb{R}}
\providecommand{\Nn}{}\renewcommand{\Nn}{\mathcal{N}}
\providecommand{\TV}{}\renewcommand{\TV}{\operatorname{TV}}
\noindent
This appendix collects four supplements to the main chapters.
Section~\ref{ha:app:audit} proves the first-order law for a mark taken at
a secret uniform date that Chapter~\ref{sec:timing} states without
derivation (Remark~5.16). Section~\ref{ha:app:dev} records two numerical
values on deterrence against nonlinear deviations, which complement the
certificates of Section~\ref{sec:timing:cert}; they are computer
certificates and recorded values, and are not theorems.
Section~\ref{ha:app:ncsr} reports a robustness check on
Table~\ref{tab:emp-active} of Chapter~\ref{ch:empirical}.
Section~\ref{ha:app:ree} constructs discontinuous rational expectations
equilibria in a multi-asset economy; it is independent of the rest of the
book and uses its own notation. Further proved complements are collected
in Appendix~\ref{app:complements}.

\section{A secret uniform audit date}\label{ha:app:audit}

Theorem~5.14 of Chapter~\ref{sec:timing} shows that a mark at the known
terminal date does not reduce the long-run rent. This section answers the
corresponding question for a mark at a secret date: under a split budget,
the rent falls linearly in the sanction rate $z$ to first order, and the
slope is an explicit total-variation distance. The result is proved for
deterministic gain schedules and for the strictly additive split of the
sanction. The case of gain schedules adapted to public order flow, and
the single undivided bond of Section~\ref{sec:timing:bond}, are not
covered. Related problems of enforcement are studied by
\citet{demarzofishmanhagerty1998} for the regulation of insider trading
and by \citet{eeckhoutpersicotodd2010} for random crackdowns, and in the
inspection games surveyed by \citet{avenhausvonstengelzamir2002}; the
proof below uses the fixed-interval smoother of
\citet{rauchtungstriebel1965}. A targeted literature search found no
earlier statement of the two-sided first-order law
\eqref{ha:eq:twosided} of Theorem~\ref{ha:thm:unif}. To our knowledge it
is new.

\subsection{Setting and statement}
The market, the posted price, the payoff $\Pi(x;l)$, the recommended
strategy $x^0$, the functions $l_u,b_u,J$, the maximiser $w$ of $J$ and
the gain $G(v)=J(w)-J(v)$ are those of Definitions~5.1, 5.2 and 5.5 and
Lemma~5.3 of Chapter~\ref{sec:timing}:
\[
 d\mu_t=-a\mu_t\,dt+\sqrt{\Sigma}\,dW^\mu_t,\quad
 dQ_t=x_t\,dt+\sigma\,dW^z_t,\quad
 \mu_0\sim\Nn(0,v_0),
\]
\[
 dp_t=-ap_t\,dt+l_t\,dQ_t,\qquad
 \dot V_t=\Sigma-2aV_t-\sigma^2l_t^2,\quad V_0=v_0,
\]
with $l_u=\sqrt{\Sigma-2au}/\sigma$, $b_u=\sigma^2l_u/u$ and
$J(u)=\sigma^2l_u-\sigma^4l_u^2/(2Tu)-kT$. Throughout this section
$a,\Sigma,\sigma,T,k,\tau>0$ and $f\ge0$ are fixed,
$0<\underline v<v_0$, $L\ge l_{v_0}$, and $I\subset(v_0,w)$ is a compact
interval such that $b_v<T$ and $J(v)>f$ for every $v\in I$. Thus
Assumption~5.4 holds for every $v\in I$. The flow budget satisfies
$C\ge\max_{v\in I}C_{\mathrm{flow}}(v)$ with
$C_{\mathrm{flow}}(v)=\sigma^2(l_v-l_w)/2$.

The audit date $S$ is uniform on $(0,H)$, independent of
$(\mu_0,W^\mu,W^z,\zeta)$ and of the trader's randomisation, and it is
not observed by the trader. The mark is $Y_S=\mu_S+\tau\zeta$ with
$\zeta\sim\Nn(0,1)$ independent of every admissible strategy, as in
Definition~5.1. A mechanism $(l,F_{\mathrm{flow}},F_{\mathrm{mark}})$
consists of a deterministic measurable gain schedule $0\le l_t\le L$ with
$\underline v\le V_t\le v$ on $[0,H]$, a charge
$0\le F_{\mathrm{flow}}\le HC$ that is a measurable function of
$Q_{[0,H]}$ only, and a charge $0\le F_{\mathrm{mark}}\le Hz$ that is a
measurable function of $(Q_{[0,H]},S,Y_S)$, such that
$\Pi(x^0;l)-\E_0F\ge fH$ with $F=F_{\mathrm{flow}}+F_{\mathrm{mark}}$.
The sum is an equality: the flow account may not be spent on the mark.
This is Definition~5.5 with the terminal mark $Y_H$ replaced by
$(S,Y_S)$. The rent is
\[
 R_H(v,z)=\inf\frac1H\Bigl[\sup_x\bigl(\Pi(x;l)-\E_xF\bigr)
 -\bigl(\Pi(x^0;l)-\E_0F\bigr)\Bigr],
\]
the infimum over these mechanisms and the supremum over admissible $x$.
The dependence on $C$ is suppressed.

For $u\in\{w\}\cup I$ put $d_u=a+\sigma^2l_u^2/u$,
\[
 g_u(r)=l_ue^{-ar}\mathbf 1_{\{r>0\}}+l_ue^{d_ur}\mathbf 1_{\{r<0\}},
 \qquad s_u^2=\tau^2+u-\frac{\sigma^2l_u^2}{2d_u}.
\]
The function $g_u$ is the kernel of the stationary two-sided smoother of
$\mu$ at error variance $u$, and $s_u^2-\tau^2$ is its error variance.
Let $B$ be a two-sided standard Brownian motion,
$m_u(s)=\sigma\int_{\R}g_u(s-t)\,dB_t$, write $\varphi_q$ for the centred
Gaussian density with standard deviation $q$, and put
\[
 \delta_v(y)=\varphi_{s_w}\bigl(y-m_w(0)\bigr)
 -\varphi_{s_v}\bigl(y-m_v(0)\bigr),\qquad
 M(v)=\E\int_{\R}\delta_v(y)^+\,dy .
\]
Thus $M(v)=\E\,\TV\bigl(\Nn(m_w(0),s_w^2),\Nn(m_v(0),s_v^2)\bigr)$ is
the expected total variation distance between the stationary conditional
laws of the mark, given the same order flow, under the invisible
deviation at $w$ and under the recommended behaviour at $v$. For
$\kappa>0$ let $\psi_\kappa(r)=\min\{1,\max\{0,r/\kappa\}\}$ and
\[
 M_\kappa(v)=\E\int_{\R}\psi_\kappa\bigl(\delta_v(y)\bigr)\,
 \delta_v(y)\,dy .
\]

\begin{theorem}[first-order law for a secret audit date]\label{ha:thm:unif}
Under the assumptions of this subsection there are constants
$c,A_1,C_1$ and, for every $\kappa>0$, constants
$\Lambda_\kappa,C_\kappa$, none depending on $v\in I$, on $z$ or on $H$,
and for every $z_1<\min_I(J-f)$ a horizon $H_0(z_1)\ge1$, such that for
all $v\in I$, $0<z\le z_1$ and $H\ge H_0(z_1)$
\begin{equation}\label{ha:eq:twosided}
 -\bigl(M(v)-M_\kappa(v)\bigr)-\frac{T\Lambda_\kappa^2}{2}\,z
 -\frac{C_\kappa}{\sqrt H}\Bigl(1+\frac1z\Bigr)
 \ \le\ \frac{G(v)-R_H(v,z)}{z}-M(v)
 \ \le\ \frac{A_1^2}{4c}\,z+\frac{C_1}{zH}.
\end{equation}
Moreover $M_\kappa\uparrow M$ uniformly on $I$ as $\kappa\downarrow0$.
Consequently
\[
 \lim_{z\downarrow0}\ \limsup_{H\to\infty}\ \sup_{v\in I}
 \left|\frac{G(v)-R_H(v,z)}{z}-M(v)\right|=0 .
\]
\end{theorem}

The order of limits is essential to the statement: the horizon tends to
infinity at fixed $z$, and then $z$ tends to zero. The constants in
\eqref{ha:eq:twosided} are not small ($\Lambda_\kappa$ is of order
$1/\kappa$), so the theorem identifies the slope at $z=0$ and gives no
useful bound at a sanction rate of practical size.

At the benchmark calibration of Remark~5.17 with $I=[0.18,0.22]$,
$\underline v=0.10$ and $\tau=0.10$, the hypotheses hold and
\[
 M(0.18)=0.28535707,\qquad M(0.20)=0.2557250026,\qquad
 M(0.22)=0.22779814
\]
(quadrature at 30 digits; these are rounded evaluations and not interval
enclosures). There $s_w^2=0.2612860930$ and $s_{0.20}^2=0.1163829787$. A
mark at the known terminal date has zero long-run value by
Theorem~5.14(3), whereas a mark at a secret date has the positive
first-order value $M(v)$ per unit of sanction rate.

\subsection{Facts used from Chapter~\ref{sec:timing}}
Let $m$ solve $dm_t=-am_t\,dt+l_w\,dQ_t$, $m_0=0$, and put $y=\mu-m$,
$h=b_w^2/(4aT)$.
\begin{enumerate}
\item[(F1)] (Theorem~5.6.) For every admissible $x$ and every
 $\mathcal F^Q$-adapted $p$ with $\E\int_0^Hp_t^2dt<\infty$, taking
 expectations in \eqref{eq:vt:charge} and dropping $-h\,\E y_H^2$,
 \[
 \E\int_0^H\Bigl[x_t(\mu_t-p_t)-\frac{x_t^2}{2T}-kT\Bigr]dt
 \le HJ(w)+hv_0-\frac{\E\int_0^H(x_t-b_wy_t)^2dt}{2T}
 +\E\int_0^H(m_t-p_t)\,dQ_t .
 \]
\item[(F2)] (Proposition~5.7 and Corollary~5.10.) For $l\equiv l_v$ let
 $B_H=\int_0^H(m_t-p_t)\,dQ_t$. Then $B_H$ is a measurable function of
 $Q_{[0,H]}$, $B_H^+\le HC_{\mathrm{flow}}(v)$ on every path,
 $\E_0B_H^+\le\beta_v\sqrt H$ with
 $\beta_v=\sigma^2(l_v-l_w)/(2\sqrt{2a})$, and
 $\Pi(x^0;l_v)\ge HJ(v)-K_v$ with
 $K_v=\sigma^4l_v^2\log(v/v_0)/(4aTv)$.
\item[(F3)] (Theorem~5.9.) With $c=\min_{v\in I}c(v)>0$ and
 $K_0=\max_{v\in I}K_0(v)$, every gain schedule with
 $\underline v\le V_t\le v$ satisfies
 $\Pi(x^0;l)\le HJ(v)+K_0-c\int_0^H[(v-V_t)+(l_t-l_v)^2]\,dt$.
\item[(F4)] (Lemma~5.8.) For a gain $\tilde l:[0,H]\to[0,L]$ with
 variance path $\tilde W$ bounded away from zero and filter $\tilde m$,
 the strategy $x_t=\alpha_t(\mu_t-\tilde m_t)$,
 $\alpha_t=\sigma^2\tilde l_t/\tilde W_t$, is admissible,
 $(\mu,\tilde m,Q)$ is jointly Gaussian,
 $\tilde m_t=\E[\mu_t\mid\mathcal F^Q_t]$,
 $\tilde W_t=\operatorname{Var}(\mu_t\mid\mathcal F^Q_t)$, $Q/\sigma$ is
 an $\mathcal F^Q$-Brownian motion on $[0,H]$, and
 $\E[x_t(\mu_t-p_t)]=\sigma^2\tilde l_t$,
 $\E x_t^2=\sigma^4\tilde l_t^2/\tilde W_t$ for every adapted
 square-integrable $p$. For $\tilde l\equiv l_w$ the variance is
 $W_t=w+(v_0-w)e^{-2at}\in[v_0,w)$, and the resulting strategy $x^w$
 satisfies $\Pi(x^w;l)\ge HJ(w)-K_w$ for every gain schedule $l$, with
 $K_w=\sigma^4l_w^2\log(w/v_0)/(4aTw)$ (the computation in the proof of
 Lemma~5.12(4) with $t_s=H$).
\end{enumerate}
The constants $K_v$, $\beta_v$, $c(v)$, $K_0(v)$ are continuous in $v$,
hence bounded on $I$.

\subsection{Two-sided kernels}
Fix a target $u\in\{w\}\cup I$ and a gain schedule $l$ with
$0\le l_t\le L$ and $\underline v\le V_t\le u$ on $[0,H]$, and consider
the strategy of (F4) with $\tilde l=l$, $\tilde W=V$. For $u=v\in I$
this is the recommended strategy $x^0$ of a mechanism; for $u=w$ and
$l\equiv l_w$ it is $x^w$. Put $d_r=a+\sigma^2l_r^2/V_r$ (a function of
time, to be distinguished from the constant $d_u$) and, for
$s\in[0,H]$,
\[
 K_s(t)=\begin{cases}
 l_te^{-a(s-t)},&0\le t\le s,\\[2pt]
 l_t\,\dfrac{V_s}{V_t}\,e^{-\int_s^td_r\,dr},&s<t\le H,
 \end{cases}
 \qquad K_s(t)=0\ \text{ for }t\notin[0,H].
\]

\begin{lemma}[fixed-interval smoother]\label{ha:lem:smoother}
Under the strategy above, the conditional law of $\mu_s$ given
$Q_{[0,H]}$ is Gaussian with mean $\int_0^HK_s(t)\,dQ_t$ and variance
$V_s-\sigma^2\int_s^HK_s(t)^2\,dt$.
\end{lemma}

\begin{proof}
This is the fixed-interval smoother of \citet{rauchtungstriebel1965} in
innovation form; the short argument is as follows. By (F4), $(\mu,Q)$ is
jointly Gaussian and $Q/\sigma$ is a Brownian motion in $\mathcal F^Q$,
so the closed linear span of $\{Q_t:t\le H\}$ in $L^2$ is
$\{\int_0^Hc\,dQ:c\in L^2[0,H]\}$ and
$\E[\mu_s\mid Q_{[0,H]}]=\int_0^HK\,dQ$ for the kernel $K$ determined by
$\sigma^2\int_0^HKc\,dt=\E[\mu_s\int_0^Hc\,dQ]$ for all $c$. For $c$
supported in $[0,s]$ the right side equals
$\E[p_s\int_0^sc\,dQ]=\sigma^2\int_0^sl_te^{-a(s-t)}c_t\,dt$, because
$p_s=\E[\mu_s\mid\mathcal F^Q_s]=\int_0^sl_te^{-a(s-t)}dQ_t$. For $c$
supported in $(s,H]$, the increments of $W^z$ after $s$ are independent
of $\mu_s$, so
$\E[\mu_s\int_s^Hc\,dQ]=\int_s^Hc_t\alpha_t\,\E[\mu_se_t]\,dt$ with
$e=\mu-p$ and $\alpha_t=\sigma^2l_t/V_t$. Since $p_s$ is
$\mathcal F^Q_t$-measurable and $\E[e_t\mid\mathcal F^Q_t]=0$,
$\E[\mu_se_t]=\E[e_se_t]$. The error solves
$de_t=-d_te_t\,dt+\sqrt\Sigma\,dW^\mu_t-l_t\sigma\,dW^z_t$, hence
$\E[e_se_t]=V_s\exp(-\int_s^td_r\,dr)$ and
$K(t)=\alpha_tV_s\sigma^{-2}\exp(-\int_s^td_r\,dr)=K_s(t)$. The
conditional variance is deterministic and equals
$\E(\mu_s-p_s)^2-\E(\int_s^HK_s\,dQ)^2=V_s-\sigma^2\int_s^HK_s^2\,dt$,
because $\int_s^HK_s\,dQ$ is the projection of $\mu_s-p_s$ on the span
of the increments of $Q$ after $s$.
\end{proof}

Put
\[
 \Delta_H(u)=\frac1H\int_0^H\bigl[(u-V_t)+(l_t-l_u)^2\bigr]dt .
\]

\begin{lemma}[kernel perturbation]\label{ha:lem:kernel}
For every target $u$ and every schedule as above
\[
 \frac1H\int_0^H\|K_s-g_u(s-\cdot)\|_{L^2(\R)}^2\,ds
 \le C_K\bigl(\Delta_H(u)+H^{-1}\bigr),
\]
where the constant $C_K$ depends only on
$(a,\sigma,\underline v,w,L,\min I)$.
\end{lemma}

\begin{proof}
Outside $[0,H]$ the difference equals $-g_u(s-t)$. Its squared norm there
is $l_u^2e^{-2as}/(2a)+l_u^2e^{-2d_u(H-s)}/(2d_u)$, whose average over
$s\in[0,H]$ is at most $l_u^2(4a^2H)^{-1}+l_u^2(4d_u^2H)^{-1}$. For
$t\le s$ the difference is $(l_t-l_u)e^{-a(s-t)}$, and integrating in
$s$ first gives at most $(2a)^{-1}\int_0^H(l_t-l_u)^2dt$. For $t>s$ write
$D=\int_s^td_r\,dr$ and split the difference as
\[
 \frac{V_s}{V_t}(l_t-l_u)e^{-D}
 +l_u\frac{V_s-V_t}{V_t}e^{-D}
 +l_u\bigl(e^{-D}-e^{-d_u(t-s)}\bigr).
\]
Since $d_r\ge a$ and $d_u\ge a$, both exponentials are at most
$e^{-a(t-s)}$, and $V_s/V_t\le w/\underline v$. The first term is then
bounded as for $t\le s$, with the additional factor
$(w/\underline v)^2$. In the second,
$|V_s-V_t|\le(u-V_s)+(u-V_t)$ because both variances are at most $u$,
and $(u-V)^2\le(w-\underline v)(u-V)$, so its contribution is at most
$2l_u^2(w-\underline v)(a\underline v^2)^{-1}\int_0^H(u-V_t)\,dt$. In
the third,
$|e^{-D}-e^{-d_u(t-s)}|\le e^{-a(t-s)}\int_s^tf_r\,dr$ with
\[
 f_r=|d_r-d_u|\le\alpha_1|l_r-l_u|+\alpha_2(u-V_r),\qquad
 \alpha_1=\frac{\sigma^2(L+l_u)}{\underline v},\quad
 \alpha_2=\frac{\sigma^2l_u^2}{\underline v\,u}.
\]
By the Cauchy--Schwarz inequality,
$(\int_s^tf)^2\le(t-s)\int_s^tf^2$, and
\[
 \iint_{\alpha,\beta\ge0}(\alpha+\beta)e^{-2a(\alpha+\beta)}
 \,d\alpha\,d\beta=\frac1{4a^3}
\]
with $\alpha=r-s$, $\beta=t-r$ shows that the integral over $s$ and $t$
is at most $(4a^3)^{-1}\int_0^Hf_r^2dr$, and
$f_r^2\le2\alpha_1^2(l_r-l_u)^2+2\alpha_2^2(w-\underline v)(u-V_r)$.
Adding the pieces with $(x_1+x_2+x_3)^2\le3(x_1^2+x_2^2+x_3^2)$ and
using $l_u\le l_{\min I}$, $u\ge\min I$ proves the claim.
\end{proof}

For a target $u$ and a schedule as above write
$\nu_s=\Nn\bigl(\int_0^HK_s\,dQ,\ \tau^2+V_s-\sigma^2\int_s^HK_s^2dt\bigr)$
for the conditional law of the mark $Y_s$ given $Q_{[0,H]}$
(Lemma~\ref{ha:lem:smoother} and the independence of $\zeta$). By (F4),
$Q=\sigma B$ on $[0,H]$ for a Brownian motion $B$, which is extended to a
two-sided one; let $\nu^\infty_s=\Nn(m_u(s),s_u^2)$ be the stationary
law built on the same $B$.

\begin{lemma}[stationary approximation of the mark]\label{ha:lem:stat}
There is a constant $A_0$, depending only on
$(a,\sigma,\tau,\underline v,w,L,\min I)$, such that for every target
$u$ and every schedule as above
\[
 \frac1H\int_0^H\E\,\TV\bigl(\nu_s,\nu_s^\infty\bigr)\,ds
 \le A_0\sqrt{\Delta_H(u)+H^{-1}} .
\]
\end{lemma}

\begin{proof}
For Gaussian laws with variances $q_1\ge q_2\ge\tau^2$, Pinsker's
inequality and $x-\log(1+x)\le x^2/2$ for $x\ge0$ give
\[
 \TV\bigl(\Nn(m_1,q_1),\Nn(m_2,q_2)\bigr)
 \le\frac12\Bigl[\frac{(q_1-q_2)^2}{2\tau^4}
 +\frac{(m_1-m_2)^2}{\tau^2}\Bigr]^{1/2}
 \le c_\tau\bigl(|m_1-m_2|+|q_1-q_2|\bigr)
\]
with $c_\tau=\max\{1/(2\tau),1/(2\sqrt2\,\tau^2)\}$. Both variances here
are at least $\tau^2$. By the It\^o isometry the expected difference of
the means is at most $\sigma\|K_s-g_u(s-\cdot)\|_{L^2(\R)}$. The
difference of the variances is at most
\[
 (u-V_s)+\sigma^2\|K_s-g_u(s-\cdot)\|_{L^2(\R)}
 \bigl(\|K_s\|_{L^2(s,\infty)}+\|g_u(s-\cdot)\|_{L^2(s,\infty)}\bigr),
\]
and the last factor is bounded by a constant, since
$0\le K_s(t)\le(w/\underline v)Le^{-a(t-s)}$ for $t>s$. Average over $s$,
apply Jensen's inequality and Lemma~\ref{ha:lem:kernel}, and note that
$H^{-1}\int_0^H(u-V_s)\,ds\le((w-\underline v)\Delta_H(u))^{1/2}$.
\end{proof}

For a schedule $l$ with target $v\in I$, let $\TV_H(l)$ be the total
variation distance between the laws of $(Q_{[0,H]},S,Y_S)$ under $x^w$
and under $x^0$.

\begin{lemma}\label{ha:lem:tv}
With $A_1$ depending only on the quantities named in
Lemma~\ref{ha:lem:stat} and on $v_0$,
$|\TV_H(l)-M(v)|\le A_1\sqrt{\Delta_H(v)+H^{-1}}$.
\end{lemma}

\begin{proof}
Under both strategies $Q/\sigma$ is a Brownian motion on $[0,H]$ by
(F4), and $S$ is independent and uniform, so the laws of
$(Q_{[0,H]},S)$ coincide and $\TV_H(l)$ is the average over $s$ of the
expected total variation distance between the two conditional laws
$\nu_s^{(w)}$ and $\nu_s^{(v)}$ of the mark, evaluated on the same path.
By stationarity of the increments of $B$,
$M(v)=\E\,\TV(\nu_s^{\infty,(w)},\nu_s^{\infty,(v)})$ for every $s$. The
triangle inequality gives
\[
 \bigl|\TV(\nu_s^{(w)},\nu_s^{(v)})
 -\TV(\nu_s^{\infty,(w)},\nu_s^{\infty,(v)})\bigr|
 \le\TV(\nu_s^{(w)},\nu_s^{\infty,(w)})
 +\TV(\nu_s^{(v)},\nu_s^{\infty,(v)}).
\]
Apply Lemma~\ref{ha:lem:stat} to $(u,l)=(v,l)$ and to
$(u,l)=(w,l_w)$. In the second case the variance is
$W_t=w+(v_0-w)e^{-2at}$ and
$\Delta_H(w)=H^{-1}\int_0^H(w-W_t)\,dt\le(w-v_0)/(2aH)$.
\end{proof}

\subsection{Proof of Theorem~\ref{ha:thm:unif}}
\emph{Upper bound in \eqref{ha:eq:twosided}: no mechanism does much
better than $zM(v)$.} Fix a mechanism for $v\in I$ and test the
deviation $x^w$. By (F4) the law of $Q_{[0,H]}$ under $x^w$ is the Wiener
law scaled by $\sigma$, as under $x^0$, so the expectations of
$F_{\mathrm{flow}}$ coincide. This is the step that uses the additive
split. Since $0\le F_{\mathrm{mark}}\le Hz$ is a function of
$(Q_{[0,H]},S,Y_S)$,
$\E_{x^w}F_{\mathrm{mark}}-\E_0F_{\mathrm{mark}}\le Hz\,\TV_H(l)$. With
(F3), (F4) and Lemma~\ref{ha:lem:tv}, and writing
$\Delta=\Delta_H(v)$, the bracket in the definition of $R_H$ divided by
$H$ is at least
\[
 G(v)+c\Delta-zM(v)-zA_1\sqrt{\Delta+H^{-1}}-\frac{K_0+K_w}{H}.
\]
Since $cq-zA_1\sqrt q\ge-z^2A_1^2/(4c)$ for $q=\Delta+H^{-1}\ge0$, and
the mechanism is arbitrary,
\[
 R_H(v,z)\ge G(v)-zM(v)-\frac{A_1^2z^2}{4c}-\frac{K_0+K_w+c}{H},
\]
which is the right inequality of \eqref{ha:eq:twosided} with
$C_1=K_0+K_w+c$. If no mechanism exists, $R_H=+\infty$ and the
inequality holds trivially.

\emph{Lower bound in \eqref{ha:eq:twosided}: a mechanism that nearly
attains $zM(v)$.} Take $l\equiv l_v$, $F_{\mathrm{flow}}=B_H^+$ and
$F_{\mathrm{mark}}=Hz\phi$ with
\[
 \phi=\Psi\bigl(Y_S,\hat m_w(S),\hat m_v(S)\bigr),\qquad
 \Psi(y,\xi,\xi')=\psi_\kappa\bigl(\varphi_{s_w}(y-\xi)
 -\varphi_{s_v}(y-\xi')\bigr),
\]
where $\hat m_u(s)=\int_0^Hg_u(s-t)\,dQ_t$. The kernel $g_u(s-\cdot)$ is
of bounded variation on $[0,H]$, so $\hat m_u(s)$ is defined on every
continuous path by integration by parts and is a measurable function of
$(Q_{[0,H]},s)$. The schedule is admissible because
$V_t=v+(v_0-v)e^{-2at}\in[v_0,v)$, and $0\le B_H^+\le HC$ by (F2). By
(F2) and $0\le\phi\le1$,
\begin{equation}\label{ha:eq:obedient}
 \Pi(x^0;l_v)-\E_0F\ge HJ(v)-K_v-\beta_v\sqrt H-Hz\,\E_0\phi
 \ge H\bigl(J(v)-z\bigr)-K_v-\beta_v\sqrt H ,
\end{equation}
so the participation constraint holds for all $v\in I$ and all
$z\le z_1<\min_I(J-f)$ as soon as
$H(\min_I(J-f)-z_1)\ge\max_IK_v+\max_I\beta_v\sqrt H$, which defines
$H_0(z_1)$.

\emph{Step 1: reduction to a reference strategy.} Let $x$ be any
admissible strategy, $\upsilon_t=x_t-b_wy_t$ and
$\mathsf e=H^{-1}\E\int_0^H\upsilon_t^2\,dt$. On the same probability
space let $x^r=b_w(\mu-m^r)$, where $m^r$ is the gain-$l_w$ filter,
started at zero, of the order flow $Q^r$ generated by $x^r$ with the
same $W^z$. The strategy $x^r$ does not depend on $x$. The noise cancels
in $Q-Q^r$, and $x-x^r=\upsilon-b_w(m-m^r)$, so
\[
 d(m-m^r)_t=-d_w(m-m^r)_t\,dt+l_w\upsilon_t\,dt,\qquad m_0-m^r_0=0,
\]
because $a+l_wb_w=d_w$. Young's convolution inequality gives
$\|m-m^r\|_{L^2[0,H]}\le(l_w/d_w)\|\upsilon\|_{L^2[0,H]}$ and therefore
$\|x-x^r\|_{L^2[0,H]}\le(1+b_wl_w/d_w)\|\upsilon\|_{L^2[0,H]}$ on every
path. The mark $Y_S$ is the same in both systems, since $\mu$, $\zeta$
and $S$ are exogenous. The function $\Psi$ is Lipschitz in $\xi$ and
$\xi'$ with constants $(\kappa s_w^2\sqrt{2\pi\mathrm e})^{-1}$ and
$(\kappa s_v^2\sqrt{2\pi\mathrm e})^{-1}$, because
$\sup|\varphi_q'|=(q^2\sqrt{2\pi\mathrm e})^{-1}$. Since $S$ is uniform
and independent of both strategies,
\begin{align*}
 \E\bigl|\hat m_u(S)[Q]-\hat m_u(S)[Q^r]\bigr|
 &\le\frac1H\,\E\int_0^H\!\!\int_0^H|g_u(s-t)|\,|x_t-x^r_t|\,dt\,ds\\
 &\le\|g_u\|_{L^1(\R)}\Bigl(\frac1H\,\E\|x-x^r\|_{L^2[0,H]}^2\Bigr)^{1/2}.
\end{align*}
Hence
\begin{equation}\label{ha:eq:lip}
 \bigl|\E_x\phi-\E_{x^r}\phi\bigr|\le\Lambda_\kappa\sqrt{\mathsf e},
 \qquad
 \Lambda_\kappa=\frac{1+b_wl_w/d_w}{\kappa\sqrt{2\pi\mathrm e}}
 \Bigl(\frac{\|g_w\|_{L^1}}{s_w^2}
 +\max_{v\in I}\frac{\|g_v\|_{L^1}}{s_v^2}\Bigr),
\end{equation}
with $\|g_u\|_{L^1}=l_u(1/a+1/d_u)$. By (F1) with $p$ the posted price
of $l\equiv l_v$, by $B_H\le B_H^+$, and by \eqref{ha:eq:lip},
\[
 \frac{\Pi(x;l_v)-\E_xF}{H}\le J(w)+\frac{hv_0}{H}
 -\frac{\mathsf e}{2T}-z\bigl(\E_{x^r}\phi-\Lambda_\kappa
 \sqrt{\mathsf e}\bigr)
 \le J(w)+\frac{hv_0}{H}-z\,\E_{x^r}\phi
 +\frac{T\Lambda_\kappa^2z^2}{2}.
\]
The right side does not depend on $x$. With the first inequality of
\eqref{ha:eq:obedient},
\begin{equation}\label{ha:eq:upperR}
 R_H(v,z)\le G(v)-z\bigl(\E_{x^r}\phi-\E_0\phi\bigr)
 +\frac{T\Lambda_\kappa^2z^2}{2}
 +\frac{hv_0+K_v}{H}+\frac{\beta_v}{\sqrt H}.
\end{equation}

\emph{Step 2: from the reference strategy to the invisible deviation.}
Apply \eqref{ha:eq:lip} to $x=x^w$. Its filter $m$ is the filter of
(F4), so $y=\mu-m$ has variance $W_t$ and
$\upsilon_t=(\sigma^2l_w/W_t-b_w)y_t$, whence
\[
 \E\upsilon_t^2=\frac{\sigma^4l_w^2(w-W_t)^2}{w^2W_t}
 \le\frac{\sigma^4l_w^2(w-v_0)^2}{w^2v_0}\,e^{-4at},
 \qquad
 \mathsf e\le\frac{\sigma^4l_w^2(w-v_0)^2}{4aw^2v_0H}.
\]
Thus $\E_{x^r}\phi\ge\E_{x^w}\phi-C_2\Lambda_\kappa H^{-1/2}$ with a
constant $C_2$.

\emph{Step 3: the stationary limit.} Under $x^w$ and under $x^0$ the
order flow is $\sigma$ times a Brownian motion $B$, extended to a
two-sided one, and Lemma~\ref{ha:lem:smoother} applies with targets
$u=w$ and $u=v$. For either strategy,
\[
 \E_{x^u}\phi=\frac1H\int_0^H\E\int_{\R}
 \Psi\bigl(y,\hat m_w(s),\hat m_v(s)\bigr)\,\nu^{(u)}_s(dy)\,ds ,
\]
and the same function of $B$ appears under both. Compare this with
\[
 P_u=\E\int_{\R}\Psi\bigl(y,m_w(s),m_v(s)\bigr)\,\nu^{\infty,(u)}_s(dy),
\]
which does not depend on $s$. Replacing $\nu^{(u)}_s$ by
$\nu^{\infty,(u)}_s$ costs at most $\E\,\TV(\nu^{(u)}_s,
\nu^{\infty,(u)}_s)$ because $0\le\Psi\le1$, and the average over $s$ is
at most $A_0\sqrt{\Delta_H(u)+H^{-1}}$ by Lemma~\ref{ha:lem:stat}. For
both schedules $l\equiv l_v$ and $l\equiv l_w$ the variance path is
$u+(v_0-u)e^{-2at}$, so $\Delta_H(u)\le(w-v_0)/(2aH)$. Replacing
$\hat m_{u'}(s)$ by $m_{u'}(s)$, $u'\in\{w,v\}$, costs at most the
Lipschitz constant of $\Psi$ times
$\E|\hat m_{u'}(s)-m_{u'}(s)|\le\sigma\|g_{u'}(s-\cdot)
\mathbf 1_{\R\setminus[0,H]}\|_{L^2}$, whose square has average over $s$
at most $\sigma^2l_{u'}^2(2a^2H)^{-1}$ by the first step of the proof of
Lemma~\ref{ha:lem:kernel}. Hence
$|\E_{x^u}\phi-P_u|\le C_3(1+\kappa^{-1})H^{-1/2}$ for $u\in\{w,v\}$,
uniformly on $I$. Finally, by the definitions of $\Psi$ and $\delta_v$
and stationarity,
\[
 P_w-P_v=\E\int_{\R}\psi_\kappa\bigl(\delta_v(y)\bigr)\,\delta_v(y)\,dy
 =M_\kappa(v).
\]
Steps 2 and 3 give
$\E_{x^r}\phi-\E_0\phi\ge M_\kappa(v)-C_4(1+\kappa^{-1})H^{-1/2}$.
Inserting this into \eqref{ha:eq:upperR}, dividing by $z$ and collecting
the terms of order $H^{-1/2}$ (for $H\ge1$) gives the left inequality of
\eqref{ha:eq:twosided}.

\emph{Step 4: uniform convergence of $M_\kappa$.} For fixed $y$ and
$\omega$, $\psi_\kappa(\delta)\delta$ increases to $\delta^+$ as
$\kappa\downarrow0$, so $M_\kappa(v)\uparrow M(v)$ by monotone
convergence. The maps $r\mapsto r^+$ and $r\mapsto\psi_\kappa(r)r$ are
Lipschitz with constants $1$ and $2$, so for $v,v'\in I$
\[
 |M_\kappa(v)-M_\kappa(v')|\le2\,\E\int_{\R}|\delta_v-\delta_{v'}|\,dy
 \le4c_\tau\bigl(\sigma\|g_v-g_{v'}\|_{L^2(\R)}+|s_v^2-s_{v'}^2|\bigr),
\]
and the same bound holds for $M$. Both functions are therefore
continuous on $I$, and Dini's theorem gives uniform convergence.

\emph{Conclusion.} In \eqref{ha:eq:twosided} take the supremum over
$v\in I$, let $H\to\infty$ at fixed $z$ and $\kappa$, then
$z\downarrow0$, then $\kappa\downarrow0$. \qed

\begin{remark}[status and scope]\label{ha:rem:unifscope}
(a) The argument does not use the benchmark calibration; it uses
Assumption~5.4 uniformly on $I$.

(b) Three hypotheses are essential to the proof. The gain schedule is
deterministic: Lemma~\ref{ha:lem:smoother} and (F3) are stated for
deterministic $l$. The split is additive: with a single charge
$0\le F\le H(C+z)$ the test of $x^w$ no longer gives the upper bound in
\eqref{ha:eq:twosided}, because the charge $F=HC\,\mathbf 1_E$, with $E$
an event attaining $\TV_H(l)$, lowers the payoff of $x^w$ relative to
$x^0$ by $HC\,\TV_H(l)$ even at $z=0$. That case is the single-bond
problem of Section~\ref{sec:timing:bond}, where Certificate~5.22 records
a positive deterrence gain for the undivided bond. The flow budget
satisfies $C\ge\max_IC_{\mathrm{flow}}$: otherwise the mechanism of the
lower bound is not available.

(c) The theorem identifies the slope at $z=0$ after $H\to\infty$. It
does not determine $G(v)-R_H(v,z)$ at a fixed positive $z$. At the
benchmark, $\Lambda_\kappa=19.81/\kappa$, and at $v=0.20$ the term
$T\Lambda_\kappa^2z/2$ in \eqref{ha:eq:twosided} is smaller than $M(v)$
only for $z<1.7\times10^{-4}\kappa^2$. In particular the value at the
slack $z=C-C_{\mathrm{flow}}(v)$ of the benchmark budget $C=0.05$ is not
determined by the theorem.

(d) For gain schedules adapted to $\mathcal F^Q$, including
discontinuous ones, the kernel perturbation argument of
Lemma~\ref{ha:lem:kernel} has not been carried out, and the statement is
open.
\end{remark}

\section{Deterrence thresholds for particular deviations}\label{ha:app:dev}

Certificate~5.24 of Chapter~\ref{sec:timing} concerns a sanction
calibrated against causal linear deviations, and Remark~5.26(3) notes
that it says nothing about nonlinear ones. This section records what is
known for nonlinear deviations in the stationary version of the same
problem: one finite-amplitude certificate and one first-order value. The
two numbers have different meanings and are not comparable as
thresholds.

For probability laws $P,P'$ and $\gamma\ge1$ let
$E_\gamma(P\|P')=\sup_E\bigl[P(E)-\gamma P'(E)\bigr]$ (the hockey-stick
divergence; $E_1$ is the total variation distance).

\begin{lemma}\label{ha:lem:thr}
Let $\mathsf A_0$ and $\mathsf A_x$ be the laws of the audit record under
recommended behaviour and under a deviation $x$ with excess profit rate
$g$. Let $0\le\varphi\le z$ be a sanction rate, a measurable function of
the record, whose mean under $\mathsf A_0$ is at most $\mathsf B$. If
$\varphi$ deters $x$, that is
$g\le\E_{\mathsf A_x}\varphi-\E_{\mathsf A_0}\varphi$, then for every
$\gamma\ge1$
\[
 z\,E_{\gamma}(\mathsf A_x\|\mathsf A_0)\ge g-(\gamma-1)\mathsf B .
\]
\end{lemma}

\begin{proof}
$g\le\E_{\mathsf A_x}\varphi-\gamma\,\E_{\mathsf A_0}\varphi
+(\gamma-1)\,\E_{\mathsf A_0}\varphi
\le zE_{\gamma}(\mathsf A_x\|\mathsf A_0)+(\gamma-1)\mathsf B$,
since $0\le\varphi/z\le1$.
\end{proof}

At the benchmark with $v=0.20$ and $\tau=0.10$ the budget for the
obedient charge is $\mathsf B=J(v)-f=0.069676862997\ldots$ The number
\[
 z_B^\ast=7.643619099702771732\ldots,\qquad\text{attained at }
 \gamma-1=\kappa^\ast=11.0164909322697\ldots,
\]
is the stationary sanction size of Certificate~5.24. It is calibrated
against the Hardy class $H^2(\mathbf C_+)$ of causal stationary linear
Gaussian deviations: by an analytic frontier computation evaluated at
high precision it is the smallest sanction size at which the bound of
Lemma~\ref{ha:lem:thr} permits deterrence of every deviation in that
class, and $\kappa^\ast$ is the value of $\gamma-1$ at which the frontier
is attained. Minimality within the class has not been enclosed in
interval arithmetic. The number is a statement about the linear class
only. It is not the minimax value of the sanction problem over all
admissible deviations, and Certificate~\ref{ha:cert:nonlin} shows that
nonlinear deviations require strictly more. (The letter $\kappa^\ast$ is
the notation of Certificate~5.24 and is unrelated to the smoothing
parameter $\kappa$ of Section~\ref{ha:app:audit}.)

\begin{certificate}[a finite-amplitude nonlinear deviation above
$z_B^\ast$]\label{ha:cert:nonlin}
Consider the stationary economy on a two-sided observation tape, an
audit window of length $1$ with a secret uniform date, and the following
deviation of finite amplitude. A two-state stationary linear Gaussian
component of size $\epsilon_{\mathrm{lin}}=1.5\times10^{-6}$ is taken
along the first-order direction of the linear frontier at
$\kappa^\ast$. To it is added, on the window $[0,1)$, the bounded
nonlinear impulse
\[
 c(e_0)=-10^{-7}\tanh(0.30\,e_0),
\]
where $e_0$ is the estimation error of the obedient filter at time $0$.
With $\gamma=1+\epsilon_{\mathrm{lin}}\kappa^\ast$, outward-rounded
interval arithmetic at $60$ decimal digits on $1{,}154$ cells encloses
the quantities of Lemma~\ref{ha:lem:thr} for this deviation (the exact
payoff of the linear component including its second-order loss, a bound
on the cross term between the two components, and an upper bound on
$E_\gamma$) and gives
\[
 z\ \ge\ 7.643677702\ \ >\ \ z_B^\ast=7.643619099\ldots
\]
The margin is $5.86\times10^{-5}$.
\end{certificate}

The content is qualitative. In this stationary setting, a sanction of
size $z_B^\ast$ with obedient mean at most $\mathsf B$ cannot deter this
deviation, so a sanction calibrated on linear deviations is too small.
The relative gap is below $10^{-5}$. The statement is confined to this
calibration, this window, the stationary two-sided tape and this
amplitude; no finite-horizon version from a non-stationary start has
been certified. The reduction from the deviation and its record law to
the enclosed quantities is implemented in the generating program and is
not reproduced as a proof here, as for the certificates of
Section~\ref{sec:timing:cert}. A second program repeated the component
bounds, replaced one Cauchy--Schwarz constant by a larger one (the value
$7.643677702$ includes that correction; the uncorrected value is
$7.643677962$) and re-added the stored cell-by-cell enclosures without
recomputing them.

The certificate does not contradict Certificate~5.24. That certificate
is a finite-horizon test at $H=160$ on the linear class with a
recalibrated sanction; the present one concerns a nonlinear deviation on
a stationary tape with a window of length $1$. The two share only the
stationary constants $z_B^\ast$ and $\kappa^\ast$.

\begin{remark}[a first-order value that is not a threshold]
\label{ha:rem:tangent}
For a one-parameter family of deviations of amplitude $\epsilon$ along a
direction $\chi$, the ratio of Lemma~\ref{ha:lem:thr} has a formal
first-order limit as $\epsilon\to0$, in which the likelihood ratio of
the record is replaced by its tangent score. For odd directions with
vanishing linear (first-chaos) component this first-order ratio has been
enclosed in interval arithmetic: for
$\chi(e)=e\exp(-e^2/(2R^2))$ minus its linear projection, $R=1.84$, the
enclosure is $[7.771223,\,7.776023]$, and for $\chi(e)=\tanh(0.30\,e)$
minus its linear projection it is $[7.769393,\,7.773477]$. As for
Certificate~\ref{ha:cert:nonlin}, the reduction to the enclosed
quantities is implemented in the generating program and is not
reproduced as a proof here, and the two enclosures are recorded from its
output without an independent recomputation. The number
$7.771223$ is therefore a lower bound for a first-order quantity. It is
not a finite-amplitude statement: turning it into a threshold for an
actual deviation requires a bound on the law of the full record under a
nonlinear deviation of positive amplitude, for which the filtering error
is no longer Gaussian, and no such bound has been obtained for these
directions (after removal of the linear projection they are unbounded).
The only finite-amplitude statement available is
Certificate~\ref{ha:cert:nonlin}, with its margin of
$5.86\times10^{-5}$. Whether the minimal sanction size against all
admissible deviations lies near $7.6437$, near $7.77$ or elsewhere is
open. A first-order problem in two Gaussian coordinates, with one
sanction required to deter every bounded odd direction, is solved
exactly in Section~\ref{cb:sec:ceil}: at the benchmark its smallest cap
is about $226.13$ (Theorem~\ref{cb:thm:ceil}, Numerical
result~\ref{cb:num:zstar}), and for the single linear direction it
returns $z_B^\ast$. That value is again a first-order one and not a
threshold for a deviation of positive amplitude.
\end{remark}

\section{Robustness note: strict benchmark matching}\label{ha:app:ncsr}

Table~\ref{tab:emp-active} of Section~\ref{sec:emp-ncsr} reports mean
net active returns of fund share classes against the additional style
index of Form N-CSR filings. Those means are computed on all rows,
including rows that are not uniquely linked to an index and are paired
by filing order (Section~\ref{sec:emp-linkage}). An earlier parse of a
separate sample of $110$ filings used a stricter rule: a share class is
matched to an index only through a shared class identifier, or when its
trust reports a single additional index whose values agree across the
trust. No fallback across funds is used. The rule matched $789$ of
$6{,}511$ share-class by horizon rows, from $29$ trusts.
Table~\ref{ha:tab:strict} reports the equity and bond rows among them.

\begin{table}[ht]
\centering
\caption{Mean net active return against the additional style index
under strict matching, sample of 110 filings. $n$ rows, $G$ trusts,
trust-clustered $t$-statistics. The six cells contain $315$ of the $789$
matched rows; the other $474$ lie outside the equity and bond cells at
the three horizons and are not tabulated.}\label{ha:tab:strict}
\small
\begin{tabular}{llrrrr}
\toprule
Mandate & Horizon & $n$ & $G$ & Net active (pp) & $t$ \\
\midrule
Equity & 1Y & 80 & 13 & $-2.37$ & $-1.35$ \\
Equity & 5Y & 80 & 13 & $+0.26$ & $+0.40$ \\
Equity & 10Y & 73 & 13 & $+0.46$ & $+1.17$ \\
Bond & 1Y & 33 & 4 & $-0.20$ & $-0.18$ \\
Bond & 5Y & 33 & 4 & $-0.10$ & $-0.17$ \\
Bond & 10Y & 16 & 3 & $+0.05$ & $+0.11$ \\
\bottomrule
\end{tabular}
\end{table}

None of the six means differs significantly from zero, whereas
Table~\ref{tab:emp-active} reports $-2.75$, $-1.71$, $-0.62$ for equity
and $-1.19$, $-0.89$, $-0.53$ for bonds, all significant. The comparison
does not refute the main table. The strict sample is a small and
selected subset of a different and smaller collection of filings, it has
between $3$ and $13$ clusters per cell, and its confidence intervals are
wide. The $95\%$ intervals implied by the reported means and
$t$-statistics, with $G-1$ degrees of freedom, are about $[-6.2,1.4]$,
$[-1.2,1.7]$ and $[-0.4,1.3]$ for equity at one, five and ten years. The
first contains the main-table mean $-2.75$; the second and third
exclude $-1.71$ and $-0.62$. The three bond intervals contain the
corresponding main-table means. On the same strict
sample the broad-index comparison retains a large negative ten-year
equity mean ($-2.77$, $t=-5.16$, $n=246$, $G=34$), so the sample is not
uninformative in general. The conclusion is limited: the negative
style-index means of Table~\ref{tab:emp-active} have not been shown to
be robust to the linkage rule, and they should be recomputed on the
uniquely linked rows of the main panel ($6{,}693$ of $8{,}731$ style
rows, Table~\ref{tab:emp-linkage}) before they are relied on. Both
samples contain surviving funds only.

\section{Discontinuous equilibria with several assets}\label{ha:app:ree}

The price function of a noisy rational expectations economy need not be
unique. For one risky asset, \citet{palvolgyiventer2015} construct a
continuum of discontinuous equilibria in which the price reveals on
which side of a linear cut the signal lies. For the multi-asset economy
with contingent claims of \citet{chabakauri2022}, whose equilibrium with
continuous prices is unique, the existence of such equilibria is left
open (in a footnote of that paper). This section constructs them
(Theorems~\ref{ha:thm:cut} and~\ref{ha:thm:cutlarge}), characterises
within the class of continuous cuts when they can exist
(Proposition~\ref{ha:prop:contcut}), and shows that no equilibrium is
fully revealing (Theorem~\ref{ha:thm:fr}). The linear-cut construction
is that of \citet{palvolgyiventer2015}; what is added is the reduction
of the multi-asset problem to one dimension and the conditions under
which it succeeds. Existence and uniqueness of equilibrium in a
class of noisy rational expectations models outside the normal case are
established by \citet{breondrish2015}. A targeted literature search,
which included the works citing \citet{chabakauri2022}, found no
construction of discontinuous equilibria with several assets and no
earlier statement of Theorems~\ref{ha:thm:cut}, \ref{ha:thm:cutlarge}
and~\ref{ha:thm:fr} or of Proposition~\ref{ha:prop:contcut}. To our
knowledge they are new; the search was not exhaustive.

The notation of this section is that of \citet{chabakauri2022} and is
independent of the rest of the book: $w$, $Q$, $z$, $s$, $k$, $h$, $D$,
$R$ and $\Gamma$ below are not the objects that carry these letters in
other chapters.

\subsection{Economy}
The economy is the complete-market case of
\citet{chabakauri2022}. There are $N\ge2$ states with probabilities
$\pi_n(\varepsilon)\propto e^{a_n+b_n\varepsilon}$, the $b_n$ distinct,
a bond with zero interest rate and $N-1$ Arrow securities. Noise supply
is $\nu\sim\Nn(0,\Sigma_\nu)$ with $\Sigma_\nu$ positive definite,
independent of $\varepsilon$. Informed traders (mass $h\in(0,1)$, CARA
coefficient $\gamma_I$) observe $\varepsilon$; uninformed traders (mass
$1-h$, coefficient $\gamma_U$) observe prices. The prior of $\varepsilon$
has density proportional to
$\sum_je^{a_j+b_j\varepsilon}\,e^{-(\varepsilon-\mu_0)^2/(2\sigma_0^2)}$,
and clearing is $h\theta_I+(1-h)\theta_U+\nu=0$. Let $\Delta a,\Delta b$
be the vectors of $a_n-a_N$, $b_n-b_N$ for $n<N$, and
\[
 k=\frac h{\gamma_I},\quad c_U=\frac{1-h}{\gamma_U},\quad
 \Gamma=k+c_U,\quad w=\Sigma_\nu^{-1}\Delta b,\quad
 Q=\Delta b^\top w>0,\quad \mathsf A=\sigma_0^{-2}+k^2Q .
\]
Let $s=k\,\Delta b\,\varepsilon+\nu$ and $z=w^\top s$. A \emph{cut} is a
measurable function $t:\R\to\R$; it divides each set $\{s=\text{const}\}$
into the two cells $\{c\,(\varepsilon-t(z))\ge0\}$, $c\in\{+1,-1\}$.

With log price ratios $y_n=\log(q_n/q_N)$, complete markets and CARA
utility give the demands
$\theta_{i,n}=\gamma_i^{-1}[\log(\pi^i_n/\pi^i_N)-y_n]$, where $\pi^i$ is
the posterior of trader type $i$. The informed log odds are
$\Delta a+\Delta b\,\varepsilon$, so clearing is equivalent to
\begin{equation}\label{ha:eq:clear}
 \Gamma y=k\Delta a+s+c_U\ell^U,\qquad
 \ell^U_n=\log(\pi^U_n/\pi^U_N).
\end{equation}
The likelihood of $\varepsilon$ given $s$ is proportional to
$\exp(k\varepsilon z-k^2Q\varepsilon^2/2)$. If the uninformed know $s$
and the cell $c$, their posterior state probabilities are therefore
proportional to
$e^{a_n}\int_{\mathrm{cell}}e^{-\mathsf Ax^2/2+B_nx}dx$ with
$B_n=b_n+\mu_0/\sigma_0^2+kz$, which depends on $s$ only through $z$.
Write $\ell^U_c(z)$ for the resulting log odds, $y(s,c)$ for the
solution of \eqref{ha:eq:clear}, and
\[
 \phi_c(z)=z+c_U\,w^\top\ell^U_c(z),\qquad c\in\{+1,-1\}.
\]

\begin{definition}\label{ha:def:cuteq}
A \emph{cut equilibrium} with cut $t$ is the price function
$(\varepsilon,\nu)\mapsto y(s,c)$ in the case where $(s,c)\mapsto y(s,c)$
is injective. It is a \emph{linear-cut equilibrium} if
$t(z)=D-z/(c_UQ)$ for some $D\in\R$, and a \emph{continuous-cut
equilibrium} if $t$ is continuous.
\end{definition}

\begin{lemma}\label{ha:lem:reduce}
A cut equilibrium is a rational expectations equilibrium in which the
uninformed learn exactly $(s,c)$ from prices, and the price is
discontinuous across $\{\varepsilon=t(w^\top s)\}$. The map $y$ is
injective if and only if $\phi_+$ and $\phi_-$ are injective and have
disjoint ranges.
\end{lemma}

\begin{proof}
If $y$ is injective, observing the price is equivalent to observing
$(s,c)$, the beliefs used to define $y$ are the conditional
probabilities given the price, demands are optimal given these beliefs,
and \eqref{ha:eq:clear} is market clearing. Applying $w^\top$ to
\eqref{ha:eq:clear} gives $w^\top(\Gamma y(s,c)-k\Delta a)=\phi_c(z)$.
If $\phi_\pm$ are injective with disjoint ranges, then $y$ determines
$c$ and $z$, hence $\ell^U_c(z)$, hence $s$ by \eqref{ha:eq:clear}.
Conversely, if $\phi_c(z)=\phi_{c'}(z')$ with $(c,z)\ne(c',z')$, choose
any $s$ with $w^\top s=z$ and put
$s'=s+c_U(\ell^U_c(z)-\ell^U_{c'}(z'))$. Then $w^\top s'=z'$ and
$y(s,c)=y(s',c')$, so $y$ is not injective. Injectivity gives
$y(s,+)\ne y(s,-)$, which is the discontinuity.
\end{proof}

\subsection{Linear cuts}

Let $\mathrm R=\bar\Phi/\varphi$ be the Mills ratio of the standard
normal law, $g=\log\mathrm R$ and $\lambda=-g'$. From
$\mathrm R'(u)=u\mathrm R(u)-1$, $\lambda(u)=1/\mathrm R(u)-u>0$, and
$g''=1-\varrho'$ where $\varrho=1/\mathrm R$ is the hazard rate. By the
inequality of \citet{sampford1953}, $0<\varrho'<1$, so $0<g''<1$: $g$ is
strictly decreasing and strictly convex. Put
$u_n=\sqrt{\mathsf A}\,t(z)-B_n/\sqrt{\mathsf A}$, so that
$u_n-u_N=-d_n$ with $d_n=\Delta b_n/\sqrt{\mathsf A}$. Completing the
square,
$\int_t^\infty e^{-\mathsf Ax^2/2+B_nx}dx
\propto\mathrm R(u_n)\,e^{B_nt}$ and
$\int_{-\infty}^te^{-\mathsf Ax^2/2+B_nx}dx
\propto\mathrm R(-u_n)\,e^{B_nt}$ with a factor that does not depend on
$n$, hence for any cut
\begin{equation}\label{ha:eq:phi}
 \phi_c(z)=z+c_U\,w^\top\Delta a+c_UQ\,t(z)
 +c_U\sum_{n<N}w_n\bigl[g(cu_n)-g(cu_N)\bigr].
\end{equation}

\begin{theorem}[linear cuts under a sign condition]\label{ha:thm:cut}
Assume that $w_n\,\Delta b_n\ge0$ for every $n<N$, for some choice of
the reference state $N$. Then for every $D\in\R$ the linear cut
$t(z)=D-z/(c_UQ)$ defines a cut equilibrium. Thus there is a continuum
of rational expectations equilibria, indexed by $D$, in which the
uninformed learn $s$ and the sign of $\varepsilon-t(z)$ and the price is
discontinuous.
\end{theorem}

The condition holds when $N=2$ and when $\Sigma_\nu$ is diagonal. These
equilibria are partially revealing and differ from the continuous
equilibrium of the economy.

\begin{proof}
For the linear cut the terms $z+c_UQ\,t(z)$ in \eqref{ha:eq:phi} sum to
$c_UQD$, so with $D^\ast=c_U(w^\top\Delta a+QD)$
\[
 \phi_c(z)-D^\ast=c_U\sum_{n<N}w_n\bigl[g(cu_n)-g(cu_N)\bigr].
\]
If $\Delta b_n>0$ then $u_n<u_N$ and $w_n\ge0$; if $\Delta b_n<0$ both
inequalities reverse; $\Delta b_n\ne0$ because the $b_n$ are distinct.
Since $g$ is strictly decreasing, every term is nonnegative for $c=+1$
and nonpositive for $c=-1$, and $Q=\sum_nw_n\Delta b_n>0$ makes one of
them nonzero. So $\phi_+>D^\ast>\phi_-$. Finally,
$du_n/dz=-\rho$ with
$\rho=\sqrt{\mathsf A}/(c_UQ)+k/\sqrt{\mathsf A}>0$ for every $n$, so
\[
 \phi_c'(z)=-c\,\rho\,c_U\sum_{n<N}w_n
 \bigl[g'(cu_n)-g'(cu_N)\bigr]>0
\]
by strict convexity of $g$ and the sign condition.
Lemma~\ref{ha:lem:reduce} applies.
\end{proof}

For the linear cut put
\[
 F_+(u)=\sum_{n<N}w_n[g(u-d_n)-g(u)],\qquad
 F_-(u)=\sum_{n<N}w_n[g(u+d_n)-g(u)],
\]
so that $\phi_+-D^\ast=c_UF_+(u_N)$ and $\phi_--D^\ast=c_UF_-(-u_N)$,
where $u_N$ decreases from $+\infty$ to $-\infty$ as $z$ increases. By
Lemma~\ref{ha:lem:reduce}, the linear cut defines a cut equilibrium if
$F_+>0>F_-$ on $\R$, $F_+$ is strictly decreasing and $F_-$ is strictly
increasing. These conditions involve only $(w,\Delta b,\mathsf A)$.

\begin{theorem}[linear cuts at high precision]\label{ha:thm:cutlarge}
For every positive definite $\Sigma_\nu$ there is $\mathsf A_0$,
depending only on $w$ and $\Delta b$, such that for
$\mathsf A\ge\mathsf A_0$ the linear cut defines a cut equilibrium for
every $D$, without any sign condition.
\end{theorem}

\begin{proof}
Since $g(u-d)-g(u)=\int_0^d\lambda(u-r)\,dr$ and
$\sum_nw_nd_n=Q/\sqrt{\mathsf A}$,
\[
 F_+(u)=\frac{Q\lambda(u)}{\sqrt{\mathsf A}}
 +\sum_nw_n\int_0^{d_n}[\lambda(u-r)-\lambda(u)]\,dr
 \ge\frac{Q\lambda(u)}{\sqrt{\mathsf A}}
 -\frac{M_2(u)}{2\mathsf A}\sum_n|w_n|\Delta b_n^2,
\]
where $M_2(u)=\sup_{|x-u|\le\bar d}g''(x)$ and $\bar d=\max_n|d_n|$,
because $\lambda'=-g''$. From $\mathrm R'=u\mathrm R-1$ and the
expansion $\mathrm R(u)=u^{-1}-u^{-3}+3u^{-5}+O(u^{-7})$ as
$u\to\infty$, one has $\lambda(u)\sim1/u$, $g''(u)\sim1/u^2$ and
$g'''(u)\sim-2/u^3$ as $u\to\infty$, while $\lambda(u)\sim|u|$,
$g''(u)\to1$ and $g'''(u)\to0$ as $u\to-\infty$. Hence the ratio
$M_2/\lambda$ is bounded on $\R$, uniformly for bounded $\bar d$, and
$F_+>0$ for large $\mathsf A$. Next,
\[
 F_+'(u)=-\sum_nw_n\int_{u-d_n}^ug''(x)\,dx
 \le-\frac{Qg''(u)}{\sqrt{\mathsf A}}
 +\frac{M_3(u)}{2\mathsf A}\sum_n|w_n|\Delta b_n^2,
\]
where $M_3(u)=\sup_{|x-u|\le\bar d}|g'''(x)|$. The ratio $M_3/g''$ is
bounded by the same asymptotics, so $F_+'<0$ for large $\mathsf A$. The
argument for $F_-$ is the same with the signs reversed. Because $\bar d$
decreases in $\mathsf A$, the bounds hold for all $\mathsf A$ beyond a
threshold.
\end{proof}

\begin{remark}[an explicit threshold]\label{ha:rem:A0}
Let $c_2=\sup g''/\lambda$ and $c_3=\sup|g'''|/g''$. Since
$|(\log\lambda)'|\le c_2$ and $|(\log g'')'|\le c_3$, the proof gives
$M_2(u)\le c_2e^{c_2\bar d}\lambda(u)$ and
$M_3(u)\le c_3e^{c_3\bar d}g''(u)$, so the conclusion of
Theorem~\ref{ha:thm:cutlarge} holds whenever
\[
 \sqrt{\mathsf A}>\max\bigl\{c_2e^{c_2\bar d},c_3e^{c_3\bar d}\bigr\}
 \,\frac{\sum_n|w_n|\Delta b_n^2}{2Q},\qquad
 \bar d=\frac{\max_n|\Delta b_n|}{\sqrt{\mathsf A}} .
\]
Numerically $c_2=0.4895$ and $c_3=0.6071$. These two values are
numerical evaluations and not proved bounds, so the explicit threshold
is a numerical statement; the existence of $\mathsf A_0$ in
Theorem~\ref{ha:thm:cutlarge} does not depend on them.
\end{remark}

\subsection{Continuous cuts and the role of the sign condition}

For a general cut, write $u=u_N(z)=\sqrt{\mathsf A}\,t(z)
-B_N(z)/\sqrt{\mathsf A}$ and substitute
$t=u/\sqrt{\mathsf A}+B_N(z)/\mathsf A$ into \eqref{ha:eq:phi}:
\begin{equation}\label{ha:eq:phigen}
 \phi_\pm(z)=\vartheta z+C_0+c_U\,H_\pm\bigl(u(z)\bigr),\qquad
 H_+(u)=\frac{Qu}{\sqrt{\mathsf A}}+F_+(u),\quad
 H_-(u)=\frac{Qu}{\sqrt{\mathsf A}}+F_-(-u),
\end{equation}
with $\vartheta=1+c_UQk/\mathsf A>0$ and
$C_0=c_Uw^\top\Delta a+c_UQ(b_N+\mu_0/\sigma_0^2)/\mathsf A$. Let
$\psi(x)=g(x)-g(-x)=\log(\bar\Phi(x)/\Phi(x))$, an odd and strictly
decreasing function, and
\[
 \Xi(u)=H_+(u)-H_-(u)=\sum_{n<N}w_n\bigl[\psi(u-d_n)-\psi(u)\bigr].
\]
From $g'(x)=x-1/\mathrm R(x)$ one obtains the limits used below:
$g(x+d)-g(x)\to0$ as $x\to+\infty$ and
$g(x+d)-g(x)-xd\to d^2/2$ as $x\to-\infty$. Hence, with
$c_0=\sum_nw_nd_n^2/2$,
\begin{equation}\label{ha:eq:Hlim}
\begin{aligned}
 H_+(u)&\to c_0\ \ (u\to-\infty),&\qquad H_+(u)&\to+\infty\ \ (u\to+\infty),\\
 H_-(u)&\to-\infty\ \ (u\to-\infty),&\qquad H_-(u)&\to c_0\ \ (u\to+\infty),
\end{aligned}
\end{equation}
and $\Xi'(u)\to\pm Q/\sqrt{\mathsf A}$ as $u\to\pm\infty$, while
$H_-'(u)\to Q/\sqrt{\mathsf A}$ as $u\to-\infty$. Consequently
$\max\{0,\Xi',-H_-'\}$ vanishes near $-\infty$, the function
\[
 \mathcal K(u)=\Xi(u)-\int_{-\infty}^u\max\{0,\Xi',-H_-'\}\,dx
\]
is finite and nonincreasing, and
$K_\infty=\lim_{u\to\infty}\mathcal K(u)\in[-\infty,\infty)$ exists.

\begin{proposition}[continuous cuts]\label{ha:prop:contcut}
\begin{enumerate}
\item[(a)] If a continuous-cut equilibrium exists, then $\Xi(u)\ge0$
 for every $u\in\R$.
\item[(b)] If $K_\infty>0$, then a continuous-cut equilibrium exists,
 with $\phi_+>D'>\phi_-$, for every level $D'\in\R$.
\end{enumerate}
Both conditions depend only on $(w,\Delta b,\mathsf A)$. Under the sign
condition of Theorem~\ref{ha:thm:cut} every term of $\Xi$ is
nonnegative.
\end{proposition}

\begin{proof}
(a) By Lemma~\ref{ha:lem:reduce}, $\phi_+$ and $\phi_-$ are injective
with disjoint ranges. They are continuous by \eqref{ha:eq:phigen},
hence strictly monotone, and their ranges are disjoint intervals, so
there is a level $D'$ with either $\phi_-\le D'\le\phi_+$ or
$\phi_+\le D'\le\phi_-$ on $\R$. Put
$\beta(z)=(D'-C_0-\vartheta z)/c_U$, a decreasing bijection of $\R$. In
the second case $H_-(u(z))\ge\beta(z)$ for all $z$, which is impossible
as $z\to-\infty$ because $H_-$ is bounded above by \eqref{ha:eq:Hlim}.
In the first case $H_-(u(z))\le\beta(z)\le H_+(u(z))$. As
$z\to-\infty$, $\beta\to+\infty$, and $H_+$ is bounded on every
half-line $(-\infty,u_1]$, so $u(z)\to+\infty$. As $z\to+\infty$,
$\beta\to-\infty$, and $H_-$ is bounded below on every half-line
$[u_1,\infty)$, so $u(z)\to-\infty$. The function $u$ is continuous
because $t$ is, so it takes every real value, and
$\Xi(u)=H_+(u)-H_-(u)\ge0$ for every $u$.

(b) Choose $\iota_0>0$ and a positive integrable function $\eta$ with
$\iota_0+\int_{\R}\eta<K_\infty$, and put
\[
 I(u)=\iota_0+\int_{-\infty}^u\bigl(\max\{0,\Xi',-H_-'\}+\eta\bigr)dx,
 \qquad\beta(u)=H_-(u)+I(u).
\]
Then $\beta'\ge\eta>0$, $\beta(u)\to-\infty$ as $u\to-\infty$ by
\eqref{ha:eq:Hlim}, and $\beta(u)\to+\infty$ as $u\to+\infty$ because
$\int^u\Xi'\to\infty$. So $\beta$ is an increasing bijection of $\R$.
Define the cut through the decreasing bijection
$z(u)=(D'-C_0-c_U\beta(u))/\vartheta$ and its continuous inverse
$u(z)$, that is $t(z)=u(z)/\sqrt{\mathsf A}+B_N(z)/\mathsf A$. By
\eqref{ha:eq:phigen},
\[
 \phi_-=D'-c_U\,I(u(z)),\qquad
 \phi_+=D'+c_U\bigl(\Xi-I\bigr)(u(z)).
\]
The function $I$ is positive and strictly increasing in $u$. The
function $\Xi-I=\mathcal K-\iota_0-\int_{-\infty}^u\eta$ is strictly
decreasing in $u$ and bounded below by
$K_\infty-\iota_0-\int_{\R}\eta>0$. Since $u(z)$ is decreasing, both
$\phi_+$ and $\phi_-$ are strictly increasing in $z$, and
$\phi_+>D'>\phi_-$. Lemma~\ref{ha:lem:reduce} applies.
\end{proof}

\begin{corollary}[no continuous cut at low precision]\label{ha:cor:smallA}
Let $\Lambda(x)=\sum_{n<N}w_n\bigl[x|x|-(x-\Delta b_n)|x-\Delta b_n|
\bigr]$. If $\Lambda(x_0)<0$ for some $x_0$, in particular if
$\sum_nw_n\Delta b_n|\Delta b_n|<0$, then for all sufficiently small
$\mathsf A$ (with $w$ and $\Delta b$ fixed) no continuous-cut
equilibrium exists.
\end{corollary}

\begin{proof}
From $\log\bar\Phi(x)=-x^2/2-\log x+O(1)$ as $x\to\infty$ and oddness,
$\psi(x)=-x|x|/2+O(\log(2+|x|))$. Therefore
$2\mathsf A\,\Xi(x/\sqrt{\mathsf A})\to\Lambda(x)$ as
$\mathsf A\to0$ for every fixed $x$, and $\Xi(x_0/\sqrt{\mathsf A})<0$
for small $\mathsf A$. Proposition~\ref{ha:prop:contcut}(a) applies. The
special case is $x_0=0$.
\end{proof}

A converse holds: if $\min_{\R}\Lambda>0$, then $\min_{\R}\Xi>0$ for all
sufficiently small $\mathsf A$, with the explicit bound
\eqref{cb:eq:xilow} (Proposition~\ref{cb:prop:diffuse}).

\begin{numresult}[a three-state example]\label{ha:num:three}
Let $N=3$, $w=(2,-1)$ and $\Delta b=(1,1.9)$, so that $Q=0.1$, the sign
condition fails and $\Lambda(0)=-1.61<0$. Evaluation of $F_\pm$ and
$\Xi$ at 30 digits gives the following.
\begin{enumerate}
\item[(i)] At $\mathsf A=1.5628$, $\min F_+=-0.346$ and
 $\min\Xi=-0.268$: the ranges of $\phi_+$ and $\phi_-$ overlap for the
 linear cut, and by Proposition~\ref{ha:prop:contcut}(a) no
 continuous-cut equilibrium exists.
\item[(ii)] $\min\Xi$ changes sign between $\mathsf A=8.14505$
 ($\min\Xi=-8.0\times10^{-8}$) and $\mathsf A=8.14515$
 ($\min\Xi=+4.4\times10^{-7}$). Below this value no continuous-cut
 equilibrium exists.
\item[(iii)] For the linear cut, $F_+>0>F_-$ holds from
 $\mathsf A\approx19.41$, but $F_+$ is not monotone until
 $\mathsf A\approx29.88$; the linear cut defines a cut equilibrium at
 $\mathsf A=29.95$ and $\mathsf A=40$ and not at $\mathsf A=29.8$.
\end{enumerate}
Between the values in (ii) and (iii) the linear cut fails, but numerical
quadrature gives $K_\infty=\min\Xi>0$ at $\mathsf A=9$, $11.1$, $15$
and $25$ (for instance $K_\infty=0.0102$ at $\mathsf A=11.1$), so by
Proposition~\ref{ha:prop:contcut}(b) continuous-cut equilibria with
nonlinear cuts exist there. At these four values the equality holds for
the following reason. Numerically $H_+'\ge0$ on $\R$, although $H_-'$
takes negative values (its minimum lies between $-0.0190$ and
$-0.0050$). Since $\Xi'+H_-'=H_+'$, this gives $-H_-'\le\Xi'$ and
$\max\{0,\Xi',-H_-'\}=\max\{0,\Xi'\}$, and $\Xi'$ changes sign once,
from negative to positive, at the minimiser $u^\ast$ of $\Xi$; hence
$\mathcal K=\Xi$ up to $u^\ast$ and $\mathcal K=\Xi(u^\ast)$ beyond it.
The two sign statements are numerical evaluations on a grid, and the
equality $K_\infty=\min\Xi$ has not been proved in general.
Proposition~\ref{cb:prop:qc} proves it whenever $\Xi$ is quasi-convex
and $H_+'\ge0$ at every point with $H_-'<0$, which covers the case
described here.
The explicit threshold of Remark~\ref{ha:rem:A0} is
$\mathsf A_0\approx329$ here, about eleven times the numerical one.
\end{numresult}

The sign condition of Theorem~\ref{ha:thm:cut} is thus needed only at
low precision $\mathsf A$, that is, when the informed trade little or the
prior is diffuse, and at low precision it cannot simply be dropped.

\subsection{No fully revealing equilibrium}

\begin{theorem}\label{ha:thm:fr}
In the economy above, no rational expectations equilibrium is fully
revealing: there is no measurable price function $y(\varepsilon,\nu)$,
continuous or not, that clears the market with optimal demands and for
which $\varepsilon$ is almost surely a function of $y$.
\end{theorem}

\begin{proof}
If $\varepsilon$ were a function of the price, the posterior of the
uninformed would be $\pi(\varepsilon)$ and every demand would be
$\theta_i=\gamma_i^{-1}(\Delta a+\Delta b\,\varepsilon-y)$. Clearing
would then force
$y=\Delta a+\Delta b\,\varepsilon+\nu/\Gamma$ almost surely. Given this
$y$, the conditional law of $\varepsilon$ has a strictly positive
density on $\R$, because $\nu$ is independent of $\varepsilon$ and has a
strictly positive Gaussian density on $\R^{N-1}$. So $\varepsilon$ is
not a function of $y$, a contradiction.
\end{proof}

The equilibria of Theorems~\ref{ha:thm:cut} and~\ref{ha:thm:cutlarge}
are therefore partially revealing by necessity. The following questions
are open: equilibria with discontinuous cut functions, with cuts that
depend on $s$ beyond $z$, or with countably many cells (the
almost fully revealing equilibria of \citet{palvolgyiventer2015} for one
asset); the boundary case $\min\Xi=0$; whether $K_\infty=\min\Xi$
without the two conditions of Proposition~\ref{cb:prop:qc}, which would make Proposition~\ref{ha:prop:contcut} an
equivalence; and the incomplete-market case with fewer than $N-1$ risky
assets.
\par\endgroup

\chapter{Further supplementary results}\label{app:complements}

% ===== module ca =====
\begingroup
\providecommand{\E}{}\renewcommand{\E}{\mathbb{E}}
\providecommand{\Pp}{}\renewcommand{\Pp}{\mathbb{P}}
\providecommand{\FQ}{}\renewcommand{\FQ}{\mathcal{F}^Q}
\providecommand{\Var}{}\renewcommand{\Var}{\operatorname{Var}}
\providecommand{\sz}{}\renewcommand{\sz}{\sigma_z}
\providecommand{\vk}{}\renewcommand{\vk}{\varkappa}
\providecommand{\ent}{}\renewcommand{\ent}{\mathsf{h}}
\noindent
This appendix collects further proved complements to
Chapters~\ref{sec:mu}, \ref{sec:cap} and~\ref{ch:dynamic-capacity} and to
Appendix~\ref{app:law4}. Each section is self-contained, states its own
class of strategies and claims nothing outside that class. No literature
search was made for these results beyond the works cited, and no
priority is claimed.

Sections~\ref{cb:sec:mark} to~\ref{cb:sec:ceil} complement other parts
of the book: Chapter~\ref{sec:timing} and Section~\ref{ha:app:dev}
(Sections~\ref{cb:sec:mark} and~\ref{cb:sec:ceil}),
Section~\ref{ha:app:ree} (Section~\ref{cb:sec:ree}) and the satellite
results of Section~\ref{sec:satellites}
(Sections~\ref{cb:sec:kyle} to~\ref{cb:sec:errtime}). Each of them
fixes its own model and notation, which are independent of the common
notation introduced next.

Sections~\ref{ca:sec:tele} to~\ref{ca:sec:multi} use the following
common notation. The fundamental is $\mu$, public order flow is
$dQ_t=x_t\,dt+\sz\,dB_t$ with $\sz>0$ and $B$ a standard Brownian motion,
the price is the exact Bayesian posterior mean
$p_t=\E[\mu_t\mid\FQ_t]$, the pricing error is $e_t=\mu_t-p_t$, and
$V=\E[e^2]$. The public filtration $\FQ$ is generated by $Q$ and, where
this is stated, by a public random variable drawn at time zero. The unit
price of trading capacity is $k>0$, and $\vk=\sqrt{2k}$. (The letter
$\kappa$ denotes $2k$ in Section~\ref{mod:ad}; the square root is used
here.)

\section{Privately adapted capacity and a finite-state fundamental}
\label{ca:sec:tele}

Theorem~\ref{dy:thm:sc} shows that capacity chosen after the insider has
seen the pricing error lowers the cost of trading, and the remark that
follows it notes that nonlinear and unbounded order rates are then not
excluded. Whether the pricing-error variance then has a positive floor
is not settled there. This section answers the question for a
fundamental with two states. There is no positive floor: the least
variance compatible with a net profit rate $F$ equals
$C_WF^2/\ln(1/F)$ to leading order as $F\downarrow0$, with an explicit
constant (Theorem~\ref{ca:thm:tele}). The rate is quadratic up to a
logarithm, whereas a public committed schedule attains only the linear
rate $F/\ell_t$ of Theorem~\ref{dy:thm:frontier}. With order rates
bounded by $M$ the least value of $V/\Pi^2$ is $C_W/\ln M$ to leading
order (Theorem~\ref{ca:thm:capped}). For a symmetric chain with more
than two states a lower bound of the same order is proved, without a
matching construction (Theorem~\ref{ca:thm:Nstate}). A fundamental with
continuous state space is treated in Section~\ref{ca:sec:ou}; the
unrestricted problem for it is taken up in Sections~\ref{gf:sec}
and~\ref{cl:sec}, where the floor is shown to be zero.

The insider observes the whole fundamental and chooses capacity after
seeing its private information. Minimising $x^2/(2T)+kT$ over $T\ge0$
gives the cost $\vk|x|$, the instantaneous-rental cost of
Section~\ref{sec-cap-cetin}, so the net profit rate is
\[
 \Pi=\E\bigl[xe-\vk|x|\bigr].
\]
A constant committed capacity costs at least as much, because
$\vk\sqrt{\E x^2}\ge\vk\,\E|x|$. Every lower bound on $V$ in this section
therefore holds for constant capacity as well.

\subsection{Setting and two lemmas}

Let $\mu$ be a Markov chain on a finite set $\{\mu_1,\dots,\mu_N\}$,
$N\ge2$, with jump rate $\nu>0$ from each state to each other state,
$\sum_j\mu_j=0$, and put $D=\max_j\mu_j-\min_j\mu_j$,
$\delta=\min_{i\ne j}|\mu_i-\mu_j|$ and
$\sigma_\mu^2=N^{-1}\sum_j\mu_j^2$. A profile is \emph{stationary and
admissible} if $(\mu,x,q)$ is jointly stationary, $\E x^2<\infty$, the
rate $x$ is nonanticipating, and
$q_j(t)=\Pp(\mu_t=\mu_j\mid\FQ_t)$. Write
\[
 \hat x=\E[x\mid\FQ],\qquad
 c_j=\E\bigl[(\mathbf 1_{\{\mu=\mu_j\}}-q_j)\,x\mid\FQ\bigr],\qquad
 c=\E[xe\mid\FQ].
\]
On $\{q_j>0\}$ one has $c_j=q_j(x_j-\hat x)$ with
$x_j=\E[x\mid\FQ,\mu=\mu_j]$. The posterior solves the filtering
equation of a finite chain observed in white noise
\citep[Chapter~9]{liptsershiryaev2001},
\begin{equation}\label{ca:eq:wonham}
 dq_j=\nu(1-Nq_j)\,dt+\frac{c_j}{\sz}\,dI_t,
\end{equation}
where $I$ is the innovation, a Brownian motion for $\FQ$. Since
$\sum_jc_j=0$ and $p=\sum_jq_j\mu_j$,
\begin{equation}\label{ca:eq:csum}
 c=\sum_j\mu_jc_j,\qquad \E c_j^2\le\E x^2<\infty .
\end{equation}

\begin{lemma}[margin]\label{ca:lem:margin}
If $\vk<D$ then $\Pi\le(1-\vk/D)\,\E|c|$. If $\vk\ge D$ then $\Pi\le0$.
\end{lemma}

\begin{proof}
$c=\E[x(\mu-p)\mid\FQ]$ and $|\mu-p|\le D$, so
$|c|\le D\,\E[|x|\mid\FQ]$. Hence
$\Pi=\E c-\vk\,\E|x|\le\E c-(\vk/D)\,\E|c|$.
\end{proof}

\begin{lemma}[occupation identity]\label{ca:lem:occ}
For every stationary admissible profile and every bounded measurable
$g\ge0$ on $[0,1]$,
\[
 \E\bigl[c_j^2\,g(q_j)\bigr]=2\sz^2\int_0^1g(y)J_j(y)\,dy,\qquad
 J_j(y)=\nu\,\E\bigl[(1-Nq_j)\mathbf 1_{\{q_j\le y\}}\bigr].
\]
Moreover $J_j(y)=\nu\,\E[(Nq_j-1)\mathbf 1_{\{q_j>y\}}]$ for all $y$, the
function $J_j$ is nondecreasing on $[0,1/N]$ and nonincreasing on
$[1/N,1]$, $0\le J_j\le\nu(N-1)/N$, and
$J_j(y)\le\nu\,\Pp(q_j\le y)$ for $y\le1/N$.
\end{lemma}

\begin{proof}
Stationarity in \eqref{ca:eq:wonham} gives $\E q_j=1/N$, that is
$\E[1-Nq_j]=0$, which is the second expression for $J_j$. Let $g$ be
continuous and put $\phi'(y)=\int_0^yg$, $\phi''=g$. By It\^o's formula
and \eqref{ca:eq:wonham}, $\phi(q_j)$ has drift
$\nu(1-Nq_j)\phi'(q_j)+c_j^2\phi''(q_j)/(2\sz^2)$ and martingale part
$\int\phi'(q_j)c_j\,dI/\sz$, which has mean zero because $\phi'$ is
bounded and $\E c_j^2<\infty$ by \eqref{ca:eq:csum}. Stationarity gives
\[
 \E\bigl[c_j^2g(q_j)\bigr]
 =-2\sz^2\nu\,\E\Bigl[(1-Nq_j)\int_0^1g(y)\mathbf 1_{\{y<q_j\}}dy\Bigr]
 =2\sz^2\int_0^1g(y)J_j(y)\,dy
\]
by Fubini's theorem and $\E[1-Nq_j]=0$. Both sides are finite measures
in $g$, so a monotone class argument extends the identity to bounded
measurable $g\ge0$. The monotonicity follows from the sign of $1-Ny$,
and nonnegativity from the first expression for $y\le1/N$ and the second
for $y>1/N$. Finally $J_j\le\nu\,\E(1-Nq_j)_+$, and
$(1-Nq)_+\le1-q$ on $[0,1]$, so
$\E(1-Nq_j)_+\le1-\E q_j=(N-1)/N$.
\end{proof}

The monotonicity is weak: $J_j$ is constant on intervals that $q_j$ does
not charge and may jump where $q_j$ has an atom.

\subsection{Two states: an exact logarithmic law}

Let $N=2$, $\mu\in\{-\Delta,\Delta\}$, and put
\[
 a=2\nu,\qquad\Sigma=2a\Delta^2=4\nu\Delta^2 .
\]
This is the market of Chapter~\ref{sec:cap} with a non-Gaussian
martingale: $d\mu=-a\mu\,dt+dM$ and $M$ has predictable bracket
$\Sigma t$. Let $q=\Pp(\mu=\Delta\mid\FQ)$ and $m=x_+-x_-$, the
difference of the conditional mean rates in the two states. Then
$c_+=q(1-q)m=-c_-$, so by \eqref{ca:eq:csum} and \eqref{ca:eq:wonham}
\[
 c=2\Delta\,q(1-q)\,m,\qquad V=4\Delta^2\,\E[q(1-q)],\qquad
 dq=\nu(1-2q)\,dt+\frac{m\,q(1-q)}{\sz}\,dI .
\]
Write $J$ for the function $J_+$ of Lemma~\ref{ca:lem:occ}. Then
$\E[c^2g(q)]=8\Delta^2\sz^2\int_0^1gJ$ and $J\le\nu/2$.

\begin{theorem}[balance, finite inequality and exact law]\label{ca:thm:tele}
Let $N=2$ and $\vk<2\Delta$. Every stationary admissible profile
satisfies
\begin{equation}\label{ca:eq:fkk}
 \E c^2=\sz^2(\Sigma-2aV).
\end{equation}
If moreover $\Pi\ge F>0$, then with $F_{\rm e}=F/(1-\vk/(2\Delta))$ and
for all $0<\theta<\varepsilon<1/2$,
\begin{equation}\label{ca:eq:three}
 F_{\rm e}\le\sz\sqrt{\frac{2\Sigma\theta}{1-2\theta}}
 +\sz\sqrt{\frac{aV\ln(\varepsilon/\theta)}{1-\varepsilon}}
 +\sz\sqrt{\frac{\Sigma V}{4\Delta^2\varepsilon(1-\varepsilon)}} .
\end{equation}
Consequently, as $F\downarrow0$,
\[
 \inf_{\Pi\ge F}V=\bigl(1+o(1)\bigr)\,\frac{C_WF^2}{\ln(1/F)},
 \qquad C_W=\frac{1}{2a\sz^2\,(1-\vk/(2\Delta))^2},
\]
where the infimum is over stationary admissible profiles.
\end{theorem}

\begin{proof}
\emph{Balance.} It\^o's formula for $q(1-q)$ and stationarity give
$\E[m^2q^2(1-q)^2]=\sz^2\nu\,\E[(1-2q)^2]$. Multiply by $4\Delta^2$ and
use $\E[(1-2q)^2]=1-V/\Delta^2$. This is \eqref{ca:eq:fkk}; it is the
innovations identity in the proof of Theorem~CAP of
Chapter~\ref{sec:cap}.

\emph{Finite inequality.} By Lemma~\ref{ca:lem:margin} with $D=2\Delta$,
$F_{\rm e}\le\E|c|$. Split $\E|c|$ over three regions of $q$.

Tails. On $\{q\le\theta\}$ the weight $1-2q$ is positive. The
Cauchy--Schwarz inequality and Lemma~\ref{ca:lem:occ} give
\begin{equation}\label{ca:eq:tail}
 \E\bigl[|c|\mathbf 1_{\{q\le\theta\}}\bigr]\le
 \Bigl(8\Delta^2\sz^2\int_0^\theta\frac{J(y)}{1-2y}\,dy\Bigr)^{1/2}
 \Bigl(\frac{J(\theta)}{\nu}\Bigr)^{1/2}
 \le J(\theta)\Bigl(\frac{8\Delta^2\sz^2\theta}{\nu(1-2\theta)}\Bigr)^{1/2},
\end{equation}
the second step because $J$ is nondecreasing on $[0,1/2]$. With
$J\le\nu/2$ the right side is at most
$\sz\sqrt{\Sigma\theta/(2(1-2\theta))}$. The set $\{q\ge1-\theta\}$ is
treated in the same way with the weight $2q-1$ and the second expression
for $J$. The two tails together give the first term of
\eqref{ca:eq:three}.

Outer bands, $\theta<\min(q,1-q)<\varepsilon$. Put $w=\min(q,1-q)$. By
the occupation identity and $J\le\nu/2$,
$\E[c^2w^{-1}\mathbf 1]\le8\Delta^2\sz^2\nu\ln(\varepsilon/\theta)
=2\Sigma\sz^2\ln(\varepsilon/\theta)$, while $w\le q(1-q)/(1-\varepsilon)$
on the bands, so $\E[w\mathbf 1]\le V/(4\Delta^2(1-\varepsilon))$. The
Cauchy--Schwarz inequality gives the second term, since
$\Sigma/(2\Delta^2)=a$.

Centre, $\varepsilon\le q\le1-\varepsilon$. Use
$\E c^2\le\sz^2\Sigma$ from \eqref{ca:eq:fkk} and
$\Pp(\varepsilon\le q\le1-\varepsilon)
\le\E[q(1-q)]/(\varepsilon(1-\varepsilon))$. This is the third term.

\emph{Lower bound in the law.} Fix $\eta\in(0,1)$ and suppose that
$V\le V_\eta=(1-\eta)C_WF^2/\ln(1/F)$ for some profile with $\Pi\ge F$,
along a sequence $F\downarrow0$. The right side of \eqref{ca:eq:three}
increases in $V$. Apply it with $V_\eta$ in place of $V$,
$\theta=V_\eta/\Delta^2$ and $\varepsilon=\ln(1/F)^{-1/2}$. The first and
third terms are $o(F)$, and $\ln(\varepsilon/\theta)=(2+o(1))\ln(1/F)$, so
the right side is
$o(F)+\sz\sqrt{2aV_\eta\ln(1/F)(1+o(1))}
=(\sqrt{1-\eta}+o(1))F_{\rm e}$, a contradiction.

\emph{Upper bound.} Fix $M>0$ and let the insider use
\[
 x=M\ \text{ if }\mu=\Delta,\ q\le\tfrac12;\qquad
 x=-M\ \text{ if }\mu=-\Delta,\ q>\tfrac12;\qquad
 x=0\ \text{ otherwise.}
\]
Then $m=M$ identically, and the filter $dq=\nu(1-2q)\,dt+(M/\sz)q(1-q)\,dI$
is a diffusion on $(0,1)$ with stationary density proportional to
$w^{-2}e^{-\epsilon/w}$, where $w=q(1-q)$ and $\epsilon=a\sz^2/M^2$; started
from this law, the profile is stationary and admissible. Substituting
$u=1/w$ on each half of $(0,1)$ and writing
\[
 J_0=\int_4^\infty\frac{e^{-\epsilon u}}{\sqrt{1-4/u}}\,du,\qquad
 J_1=\int_4^\infty\frac{e^{-\epsilon u}}{u\sqrt{1-4/u}}\,du,\qquad
 J_x=\tfrac12\Bigl(J_0-\frac{e^{-4\epsilon}}{\epsilon}\Bigr),
\]
one finds $\E[q(1-q)]=J_1/J_0$ and
$\E|x|=M\,\E\min(q,1-q)=MJ_x/J_0$, hence
\[
 V=4\Delta^2\frac{J_1}{J_0},\qquad
 \Pi=M\,\frac{2\Delta J_1-\vk J_x}{J_0}.
\]
The substitution $u=2+2\cosh t$ gives
$J_1=e^{-2\epsilon}K_0(2\epsilon)$ and
$J_0=2e^{-2\epsilon}(K_0(2\epsilon)+K_1(2\epsilon))$ with the modified
Bessel functions $K_0,K_1$. Let $L=\ln(1/\epsilon)$ and let $\gamma_E$ be
Euler's constant. The expansions of $K_0$ and $K_1$ at zero give
\[
 V=\frac{2\Sigma\sz^2}{M^2}(L-\gamma_E)+O\Bigl(\frac{L^2}{M^4}\Bigr),\qquad
 \Pi=\frac{a\sz^2}{M}\bigl[(2\Delta-\vk)(L-\gamma_E)-\vk\bigr]
 +O\Bigl(\frac{L^2}{M^3}\Bigr),
\]
and therefore, with $s=\vk/(2\Delta-\vk)$,
\begin{equation}\label{ca:eq:VL}
 \frac{VL}{\Pi^2}=2C_W\Bigl(1+\frac{\gamma_E+2s}{L}
 +\frac{(\gamma_E+s)(\gamma_E+3s)}{L^2}+O(L^{-3})\Bigr).
\end{equation}
For large $M$ the profit $\Pi(M)$ is positive, continuous and tends to
$0$, so every small $F$ equals $\Pi(M)$ for some $M$, and then
$L=(2+o(1))\ln(1/F)$.
\end{proof}

The convergence in the exact law is slow, because the relative
correction is of order $\ln\ln(1/F)/\ln(1/F)$: in a numerical evaluation
of the closed forms at $a=\sz=\Delta=1$ and $\vk=\tfrac12$, the ratio
$V\ln(1/\Pi)/(C_W\Pi^2)$ of the bang-bang profile is $0.69$ at
$M=10^4$ and $0.93$ at $M=10^{32}$, while \eqref{ca:eq:VL} is accurate
to $5\times10^{-7}$ at the latter value.

\begin{theorem}[bounded intensity]\label{ca:thm:capped}
Let $N=2$ and $\vk<2\Delta$. Every stationary admissible profile with
$|x|\le M$ satisfies $V\ge\sz^2\Sigma/(M^2+2a\sz^2)$, and
\[
 \inf_{|x|\le M,\ \Pi>0}\frac{V\ln M}{\Pi^2}=C_W\,(1+o(1))
 \qquad(M\to\infty).
\]
\end{theorem}

\begin{proof}
Here $|m|\le2M$, so $|c|\le4\Delta Mq(1-q)$ and
$\E c^2\le4\Delta^2M^2\E[q(1-q)]=M^2V$; with \eqref{ca:eq:fkk} this is
the first bound. The same inequality in the occupation identity gives
the inequality of measures
$J(y)\,dy\le(2M^2/\sz^2)\,y^2(1-y)^2\,\Pp(q\in dy)$ on $[0,1]$. On
$(0,\tfrac12)$ the nondecreasing function $J$ satisfies
$dJ=\nu(1-2y)\,\Pp(q\in dy)$, hence
\[
 dJ\ \ge\ \epsilon_M\,\frac{1-2y}{y^2(1-y)^2}\,J(y)\,dy,
 \qquad\epsilon_M=\frac{\nu\sz^2}{2M^2}=\frac{a\sz^2}{4M^2}.
\]
The function $-1/(y(1-y))$ is a primitive of $(1-2y)/(y^2(1-y)^2)$, so
$J(y)\exp(\epsilon_M/(y(1-y)))$ is nondecreasing on $(0,\tfrac12]$, and
\[
 J(y)\le\frac\nu2\exp\Bigl(-\epsilon_M\Bigl(\frac1{y(1-y)}-4\Bigr)\Bigr),
 \qquad0<y\le\tfrac12,
\]
and symmetrically on $[\tfrac12,1)$. In \eqref{ca:eq:tail} the tail term
of \eqref{ca:eq:three} therefore carries the factor
$\exp(-\epsilon_M(1/(\theta(1-\theta))-4))$. Take
$\theta=\epsilon_M/(2\ln(1/\epsilon_M))$: the factor is at most
$\epsilon_M^2e^{4\epsilon_M}$, and the tail term is $o(\sqrt V)$ by the
first bound. Take $\varepsilon=(\ln M)^{-1/3}$. Then
$\ln(\varepsilon/\theta)\le(2+o(1))\ln M$, the third term is
$O(\sqrt V(\ln M)^{1/6})$, and \eqref{ca:eq:three} with $F=\Pi$ reads
$\Pi/(1-\vk/(2\Delta))\le(1+o(1))\,\sz\sqrt{2aV\ln M}$, uniformly over
the profiles. This is the lower bound. The profile in the proof of
Theorem~\ref{ca:thm:tele} has $|x|\le M$ and $L=2\ln M+O(1)$, and
attains it by \eqref{ca:eq:VL}.
\end{proof}

\subsection{More than two states}

\begin{theorem}[floor for the symmetric chain]\label{ca:thm:Nstate}
Let $N\ge2$ and $\vk<D$. Every stationary admissible profile with
$\Pi\ge F>0$ satisfies, as $F\downarrow0$ and uniformly over profiles,
\[
 V\ge(1-o(1))\,
 \frac{\delta^2F^2}{16(N-1)\,\nu\,\sigma_\mu^2\,\sz^2\,(1-\vk/D)^2\ln(1/F)} .
\]
For the three states $\{-\Delta,0,\Delta\}$ the sharper bound
\[
 V\ge(1-o(1))\,
 \frac{3F^2}{32\,\nu\,\sz^2\,(1-\vk/(2\Delta))^2\ln(1/F)}
\]
holds. For $N=2$ the first bound is the lower bound of
Theorem~\ref{ca:thm:tele}.
\end{theorem}

\begin{proof}
Put $v=\Var(\mu\mid\FQ)$. Then $V=\E v$ and
$v=\tfrac12\sum_{i,j}q_iq_j(\mu_i-\mu_j)^2
\ge(\delta^2/2)\sum_jq_j(1-q_j)$. By \eqref{ca:eq:csum} and
Lemma~\ref{ca:lem:margin},
$F/(1-\vk/D)\le\sum_j|\mu_j|\,\E|c_j|$. Split each $\E|c_j|$ as in the
proof of Theorem~\ref{ca:thm:tele}, with $0<\theta<\varepsilon<1/N$.
Both tails are $O(\sqrt\theta)$: weight with $1-Nq_j$ on
$\{q_j\le\theta\}$ and with $Nq_j-1$ on $\{q_j\ge1-\theta\}$ and use
Lemma~\ref{ca:lem:occ}. The centre is $O(\sqrt{V/\varepsilon})$, because
$\E c_j^2=2\sz^2\int_0^1J_j\le2\sz^2\nu$ and
$\Pp(\varepsilon\le q_j\le1-\varepsilon)\le2V/(\delta^2\varepsilon
(1-\varepsilon))$. On the two outer bands together, with
$w=\min(q_j,1-q_j)$ and $J_j\le\nu(N-1)/N$,
\[
 \E[c_j^2w^{-1}\mathbf 1]\le4\sz^2\nu\,\tfrac{N-1}{N}\ln(\varepsilon/\theta),
 \qquad
 \E[w\mathbf 1]\le\frac{\E[q_j(1-q_j)]}{1-\varepsilon}.
\]
Let $V_\eta$ be the value being tested, as in the proof of
Theorem~\ref{ca:thm:tele}, and choose $\theta=V_\eta$ and
$\varepsilon=\ln(1/F)^{-1/2}$, so that $\ln(1/\theta)=(2+o(1))\ln(1/F)$
and the tails and the centre are $o(F)$. The Cauchy--Schwarz inequality
over $j$ with $\sum_j\mu_j^2=N\sigma_\mu^2$ and
$\sum_j\E[q_j(1-q_j)]\le2V/\delta^2$ gives
\[
 \frac{F}{1-\vk/D}\le(1+o(1))
 \Bigl(16(N-1)\,\nu\,\sz^2\sigma_\mu^2\,\frac{V}{\delta^2}\,\ln(1/F)\Bigr)^{1/2}.
\]
For the three states the term with $\mu_j=0$ is absent,
$\sum_j\mu_j^2=2\Delta^2$, and
$v=\Delta^2[q_+(1-q_+)+q_-(1-q_-)+2q_+q_-]$ gives
$q_+(1-q_+)+q_-(1-q_-)\le v/\Delta^2$, which improves the constant by
the factor $2$. For $N=2$ one has $\delta=2\Delta$,
$\sigma_\mu^2=\Delta^2$ and $4\nu=2a$.
\end{proof}

\begin{remark}[scope]\label{ca:rem:Nscope}
No matching upper bound is claimed for $N\ge3$, and the general constant
is not sharp at $N=3$, where it is half of the constant in the second
display. The restriction to the symmetric complete graph enters through
the drift $\nu(1-Nq_j)$ in \eqref{ca:eq:wonham}, on which
Lemma~\ref{ca:lem:occ} rests. Birth and death chains are not treated.
\end{remark}

\section{Privately adapted capacity and a Gaussian fundamental}
\label{ca:sec:ou}

For the Ornstein--Uhlenbeck fundamental of Chapter~\ref{sec:cap} the
question of Section~\ref{ca:sec:tele} is not answered in this appendix:
no floor and no rate is proved here for unrestricted privately adapted
strategies. Sections~\ref{gf:sec} and~\ref{cl:sec} show that the floor
is zero and that the least variance at profit $F$ is at most of order
$F/\sqrt{\ln(1/F)}$, improved to $F/\ln(1/F)$ in Corollary~\ref{df:cor:log}; a
lower bound on its order is open. This section
proves variance floors in four restricted classes
(Theorems~\ref{ca:thm:thr}, \ref{ca:thm:leak}, \ref{ca:thm:impact}
and~\ref{ca:thm:public}) and shows that in the last of them, in which
the profit is earned in a publicly announced regime, the least variance
is of exact order $F$ when $a=0$, between $2kF/c_0$ and
$27kF/(\pi c_0)$ with $c_0=\sz\sqrt\Sigma$
(Theorem~\ref{ca:thm:clock}). The upper constant is the frontier
$\tfrac{27}{2}kF/F_c$ of Theorem~\ref{dy:thm:frontier} at $a\downarrow0$
with $k$ replaced by $2k/\pi$, the replacement that
Theorem~\ref{dy:thm:sc} finds for contingent capacity.

Let $d\mu=-a\mu\,dt+\sqrt\Sigma\,dW$ with $a\ge0$, $\Sigma>0$ and $W$ a
Brownian motion independent of $B$. A profile is stationary, the rate
$x$ is nonanticipating and adapted to the insider's information, with
$\E x^2<\infty$, and the price is the exact Bayesian posterior mean.
Write $c=\E[xe\mid\FQ]$, $\lambda=c/\sz^2$ and $\hat x=\E[x\mid\FQ]$. The
innovations representation gives
\begin{equation}\label{ca:eq:de}
 de=-ae\,dt-\lambda(x-\hat x)\,dt+\sqrt\Sigma\,dW-\sz\lambda\,dB,
 \qquad\Sigma=2aV+\sz^2\,\E\lambda^2 ,
\end{equation}
the second relation being the innovations identity of
Chapter~\ref{sec:cap}. The net profit rate is
$\Pi=\E[xe-\vk|x|]$, as in Section~\ref{ca:sec:tele}.

\begin{lemma}[It\^o--Tanaka identity]\label{ca:lem:tanaka}
For $\kappa_0>0$ let $g(e)=\operatorname{sign}(e)(|e|-\kappa_0)_+$.
Assume that the local martingale
$\int g(e)(\sqrt\Sigma\,dW-\sz\lambda\,dB)$ has mean zero and that
$\lambda\hat x\,g(e)$ and $\lambda x\,g(e)$ are integrable. Then
\begin{equation}\label{ca:eq:tanaka}
 \E\bigl[\lambda(x-\hat x)g(e)\bigr]+a\,\E[e\,g(e)]
 =\tfrac12\,\E\bigl[(\Sigma+\sz^2\lambda^2)\mathbf 1_{\{|e|>\kappa_0\}}\bigr].
\end{equation}
\end{lemma}

\begin{proof}
The function $f(e)=\tfrac12(|e|-\kappa_0)_+^2$ is continuously
differentiable with $f'=g$, and $g$ is Lipschitz with derivative
$\mathbf 1_{\{|e|>\kappa_0\}}$ almost everywhere. The It\^o--Tanaka
formula applied to $f(e)$ along \eqref{ca:eq:de}, whose martingale part
has bracket $(\Sigma+\sz^2\lambda^2)\,dt$, and stationarity of $f(e)$
give the identity.
\end{proof}

In the three theorems that follow, the hypotheses of
Lemma~\ref{ca:lem:tanaka} are assumed for the value of $\kappa_0$ used
in the proof.

\begin{theorem}[threshold-supported strategies]\label{ca:thm:thr}
Assume $xe\ge0$ and $x=0$ on $\{|e|<\theta\}$ for some $\theta>0$. Let
$s=1$ if $\hat x=0$ or $\E[g(e)\mid\FQ]=0$ at $\kappa_0=\theta/3$, and
$s=2$ otherwise. Then
\[
 V\ge\frac{\theta^2}{27s^2+2a\theta^2/\Sigma}.
\]
If in addition $\theta\ge\vk$, then $V\ge2k/(27s^2+4ak/\Sigma)$.
\end{theorem}

\begin{proof}
Take $\kappa_0=\theta/(3s)$. Here $\lambda\ge0$. Where $x\ne0$ one has
$|e|\ge\theta$ and $x$ has the sign of $e$, so
$xg(e)\ge(1-\kappa_0/\theta)xe$ and
$\E[\lambda xg(e)]\ge(1-\kappa_0/\theta)\,\E[\lambda c]
=(1-\kappa_0/\theta)\sz^2\E\lambda^2$. Next,
$|\E[g(e)\mid\FQ]|\le\kappa_0$ because $|e-g(e)|\le\kappa_0$ and
$\E[e\mid\FQ]=0$, and $|\hat x|\le c/\theta=\sz^2\lambda/\theta$ because
$|x|\le xe/\theta$. Hence
$|\E[\lambda\hat xg(e)]|\le(s-1)(\kappa_0/\theta)\sz^2\E\lambda^2$.
Insert both bounds into \eqref{ca:eq:tanaka}, drop the nonnegative drift
term, bound the right side by
$\tfrac12\Sigma\,\Pp(|e|>\kappa_0)+\tfrac12\sz^2\E\lambda^2$ and use
$\sz^2\E\lambda^2=\Sigma-2aV$:
\[
 \Pp(|e|>\kappa_0)\ge\Bigl(1-\frac{2s\kappa_0}{\theta}\Bigr)
 \Bigl(1-\frac{2aV}{\Sigma}\Bigr)=\frac13\Bigl(1-\frac{2aV}{\Sigma}\Bigr).
\]
Then $V\ge\kappa_0^2\,\Pp(|e|>\kappa_0)$ gives the first bound, which
increases in $\theta$; put $\theta^2=2k$ for the second.
\end{proof}

\begin{remark}\label{ca:rem:thr}
The hypothesis $\theta\ge\vk$ cannot be replaced by profitability. A
strategy with a threshold below $\vk$ loses on small errors and may
still earn a positive profit from large ones, so a positive profit does
not imply $\theta\ge\vk$.
\end{remark}

\begin{theorem}[leakage below the threshold]\label{ca:thm:leak}
Assume $xe\ge0$, $\E\lambda^2>0$, and $\hat x=0$ or
$\E[g(e)\mid\FQ]=0$. For $\theta>0$ put
$\varrho=\E[\lambda xe\mathbf 1_{\{|e|<\theta\}}]/(\sz^2\E\lambda^2)$, the
share of the information flow generated below the threshold. If
$\varrho<1/2$, then
\[
 V\ge\frac{\theta^2(1-2\varrho)^3}
 {27(1-\varrho)^2+2a\theta^2(1-2\varrho)^3/\Sigma}.
\]
\end{theorem}

\begin{proof}
Since $xg(e)\ge0$ everywhere,
$\E[\lambda xg(e)]\ge(1-\kappa_0/\theta)\,
\E[\lambda xe\mathbf 1_{\{|e|\ge\theta\}}]
=(1-\kappa_0/\theta)(1-\varrho)\sz^2\E\lambda^2$, and as before
$\Pp(|e|>\kappa_0)\ge[1-2\varrho-2(1-\varrho)\kappa_0/\theta]
(1-2aV/\Sigma)$. Take $\kappa_0=u\theta$ with
$u=(1-2\varrho)/(3(1-\varrho))$, which maximises
$u^2[1-2\varrho-2(1-\varrho)u]$, and use
$V\ge\kappa_0^2\,\Pp(|e|>\kappa_0)$.
\end{proof}

\begin{theorem}[bounded price impact]\label{ca:thm:impact}
Assume $xe\ge0$, $\hat x=0$ or $\E[g(e)\mid\FQ]=0$ at $\kappa_0=\vk$,
$\underline\lambda\le\lambda\le\bar\lambda$ with
$\underline\lambda\ge0$, and $\Pi\ge F$. Then
\[
 V\ge\frac{4k\,\underline\lambda}{\Sigma+\sz^2\bar\lambda^2}\,F .
\]
\end{theorem}

\begin{proof}
At $\kappa_0=\vk$ one has $xg(e)\ge xe-\vk|x|$ and $xg(e)\ge0$, so
\eqref{ca:eq:tanaka} gives
$\underline\lambda F\le\E[\lambda xg(e)]
\le\tfrac12(\Sigma+\sz^2\bar\lambda^2)\,\Pp(|e|>\vk)$. Use
$V\ge\vk^2\,\Pp(|e|>\vk)$.
\end{proof}

\subsection{Publicly announced harvest regimes}

A \emph{public harvest regime} of a profile is an $\FQ$-adapted process
$\eta$ with values in $\{0,1\}$, jointly stationary with the profile,
with $p_\eta=\Pp(\eta=1)>0$, such that the regime alone earns at least
$F>0$:
\[
 \E\bigl[(xe-\vk|x|)\mathbf 1_{\{\eta=1\}}\bigr]\ge F .
\]
Put $V_\eta=\E[e^2\mid\eta=1]$.

\begin{theorem}[floors with a public harvest regime]\label{ca:thm:public}
Let a profile have a public harvest regime with $V_\eta\ge\vk^2=2k$.
\begin{enumerate}
\item[(1)] $2aV^2-\Sigma V+2kF^2/\sz^2\le0$.
\item[(2)] If $\E[c^2\mid\eta=1]\le\sz^2(\Sigma-2aV_\eta)$ and
 $\Sigma>4ak$, then $V\ge2kF/(\sz\sqrt{\Sigma-4ak})$.
\item[(3)] If $a=0$ and $\E[c^2\mid\eta=1]\le\sz^2\Sigma$, then
 $V\ge2kF/(\sz\sqrt\Sigma)$.
\end{enumerate}
\end{theorem}

\begin{proof}
Because $\eta$ is public, $F\le\E[xe\mathbf 1_{\{\eta=1\}}]
=\E[c\,\mathbf 1_{\{\eta=1\}}]$, and $V\ge p_\eta V_\eta\ge2kp_\eta$. For (1),
$\E[c\,\mathbf 1_{\{\eta=1\}}]\le\sqrt{p_\eta}\,(\E c^2)^{1/2}
=\sqrt{p_\eta}\,\sz\sqrt{\Sigma-2aV}$ by \eqref{ca:eq:de}, so
$F^2\le(V/2k)\sz^2(\Sigma-2aV)$. For (2),
$F\le p_\eta\,\sz\sqrt{\Sigma-2aV_\eta}$, which forces $\Sigma>2aV_\eta$,
and
$V\ge p_\eta V_\eta\ge(F/\sz)\,V_\eta/\sqrt{\Sigma-2aV_\eta}$; the right
side increases in $V_\eta\ge2k$. Part (3) is part (2) at $a=0$.
\end{proof}

\begin{theorem}[the linear rate is attained]\label{ca:thm:clock}
Let $a=0$ and $c_0=\sz\sqrt\Sigma$. For every sufficiently small $F>0$
there is a periodic profile with rates $x_t=\beta_te_t$ and a
deterministic clock, stationary after a uniform random phase that is
public, which has a public harvest regime satisfying the hypotheses of
Theorem~\ref{ca:thm:public}(3), and for which
\[
 \Pi\ge F,\qquad V\le\frac{27k}{\pi c_0}\,F+O(F^2).
\]
Hence the infimum of $V$ over the profiles with $a=0$ that have a public
harvest regime with $V_\eta\ge2k$ and
$\E[c^2\mid\eta=1]\le\sz^2\Sigma$ satisfies
\[
 \frac{2k}{c_0}\,F\ \le\ \inf V\ \le\ \frac{27k}{\pi c_0}\,F+O(F^2).
\]
\end{theorem}

\begin{proof}
Let $x_t=\beta_te_t$ with $\beta$ a deterministic function of the clock.
The phase is public, so given $\FQ_t$ the error is Gaussian with a
deterministic variance $v$ solving $\dot v=\Sigma-\beta^2v^2/\sz^2$, the
price is the exact posterior mean, $c=\beta v$, and the net profit rate
at clock time $t$ is $\beta v-\vk\beta\sqrt{2v/\pi}$. Put
\[
 v_2=\frac{9k}{\pi},\qquad\varepsilon=F,\qquad h=F^{10}.
\]

\emph{Harvest.} Hold $v=v_2$ with $\beta=c_0/v_2$ for a duration $1/F$.
Since $\vk\sqrt{2/(\pi v_2)}=2/3$, the net profit rate is $c_0/3$.
Further $v_2\ge2k$ and $c^2=c_0^2=\sz^2\Sigma$, so the regime
$\eta=\mathbf 1_{\{\text{harvest}\}}$, a function of the public clock,
satisfies the hypotheses of Theorem~\ref{ca:thm:public}(3).

\emph{Pulse.} Use $\beta=\sz/(\varepsilon\sqrt h)$ until $v=\varepsilon^2$.
While $v\ge\varepsilon^2$ one has $v^2/(\varepsilon^2h)\ge2\Sigma$, because
$h\le\varepsilon^2/(2\Sigma)$ for small $F$, so
$\dot v\le-v^2/(2\varepsilon^2h)$. From any starting value this gives
$v_t\le2\varepsilon^2h/t$, so the pulse lasts at most $2h$ and its capacity
cost $\int\vk\beta\sqrt{2v/\pi}\,dt$ is at most
$4\sqrt{2/\pi}\,\vk\sz\sqrt h$. Its gross profit $\beta v$ is
nonnegative.

\emph{Period.} One period consists of the harvest, one pulse, then $n$
repetitions of a silent interval ($\beta=0$, $v$ rising from
$\varepsilon^2$ to $2\varepsilon^2$ in time $\varepsilon^2/\Sigma$) followed by
a pulse, then a silent ramp from $\varepsilon^2$ to $v_2$ of duration
$(v_2-\varepsilon^2)/\Sigma$. Choose $n$ so that the share of the harvest
in the period is $p_2=(3F/c_0)(1+F)$ up to a relative error $O(F^4)$,
which is the effect of changing $n$ by one. The period is of order
$F^{-2}$ and $n$ of order $F^{-4}$. The pulse cost per unit time is
$O(F^3)$, so $\Pi\ge p_2c_0/3-O(F^3)\ge F$ for small $F$, and the harvest
alone earns $p_2c_0/3\ge F$. The variance is $p_2v_2$ from the harvest,
at most $2\varepsilon^2$ from the repetitions and $O(F^2)$ from the ramp
and the pulses. The lower bound is Theorem~\ref{ca:thm:public}(3).
\end{proof}

\begin{remark}[what is not proved]\label{ca:rem:ouopen}
The public measurability of the harvest regime is essential in
Theorem~\ref{ca:thm:public}: the first line of its proof fails for a
regime that depends on private information, for instance on a private
hitting time of the pricing error. For such regimes, and for
unrestricted privately adapted strategies with an Ornstein--Uhlenbeck
fundamental, no floor and no rate is proved in this appendix.
Theorem~\ref{ca:thm:tele}
shows that for a two-state fundamental the rate is of order
$F^2/\ln(1/F)$ and not of order $F$. For the Ornstein--Uhlenbeck
fundamental (including $a=0$) a regime that depends on private
randomisation gives a variance of order at most $F/\sqrt{\ln(1/F)}$ in
the mirror decoy (Corollary~\ref{cl:cor:o2}) and $F/\ln(1/F)$ in the push
decoy (Corollary~\ref{df:cor:log}), so a linear bound of the form of
Theorem~\ref{ca:thm:public} cannot hold without public measurability.
\end{remark}

\section{The variance cost of a funded profit under a capacity ceiling}
\label{ca:sec:ceil}

Theorem~\ref{dy:thm:frontier} shows that with public committed capacity
schedules and no bound on capacity the least average variance at a
funded profit $F\le F_t$ is $F/\ell_t$, attained in the limit by
capacity bursts. Section~\ref{sec:cap-continuum} and
Corollary~\ref{fr2:C:det} bound the surplus under a cap $K\le B$ by the
common tangent $L_B$, and the remark after
Corollary~\ref{dy:cor:cliff} notes that $L_B$ tends to the ray $\ell_tV$
as $B\to\infty$. This section gives the rate. For linear rent ($p=1$) the
excess of the least average variance over $F/\ell_t$ is
$(1-w)C_0/(\ell_t\sqrt B)$ to leading order when $F=wF_t$, $0<w<1$, with
an explicit $C_0$ and matching constructions
(Theorem~\ref{ca:thm:ceiling}), and of order $1/B$ in the boundary layer
$1-w=O(B^{-1/2})$, with an explicit limit
(Theorem~\ref{ca:thm:layer}). Switching points at a finite ceiling are
not determined.

Fix $a\ge0$ and $\Sigma>4ak$, put $A(V)=\Sigma-2aV$ and
$V_0=\Sigma/(2a)$ ($V_0=\infty$ if $a=0$). A \emph{schedule} with
ceiling $B>0$ is a measurable triple $(V,s,T)$ on $[0,\infty)$ with $V>0$
absolutely continuous, $V(0)=V_{\rm in}\in(0,V_0)$, $s\ge0$,
$0\le T\le B$ and $\dot V=A(V)-s^2$. Its surplus flow is
\[
 \pi=\sz s-\frac{\sz^2s^2}{2TV}-kT
\]
($\pi=0$ if $s=T=0$, and $\pi=-\infty$ if $s>0=T$). This is the Gaussian
linear class of Definition~\ref{dy:def:market} with one insider, linear
rent, deterministic slope $\beta=\sz s/V$ and deterministic capacity
$T$. Write $\bar V_H$ and $\bar\pi_H$ for time averages over $[0,H]$.
Let $\Phi(V)=\sz\sqrt{A(V)}\,(1-\sqrt{2k/V})$ on $[2k,V_0)$. It is
strictly concave (Proposition~\ref{fr2:P:HB}(ii)) and vanishes at $2k$,
so $\Phi(V)/V$ has a unique maximiser, the point $V_t$ of
Theorem~\ref{dy:thm:frontier}. As there, $F_t=\Phi(V_t)$ and
$\ell_t=F_t/V_t=\Phi'(V_t)$. Put
\[
 D_2=-V_t^2\,\Phi''(V_t)>0,\qquad C_0=\sz\sqrt{2\ell_t\Sigma}.
\]
For $a=0$: $V_t=9k/2$, $F_t=\sz\sqrt\Sigma/3$ and
$\ell_t=2\sz\sqrt\Sigma/(27k)$. For $w\in(0,1)$ define the excess
variance
\[
 \mathcal E(B,w)=\inf\Bigl\{\liminf_{H\to\infty}\bigl(\bar V_H-wV_t\bigr):
 \text{schedules with ceiling $B$ and }
 \liminf_{H\to\infty}\bar\pi_H\ge wF_t\Bigr\}.
\]

\begin{lemma}[storage inequality]\label{ca:lem:storage}
Let
\[
 \ell(V)=-\frac{\sz^2A(V)}{2B}\Bigl(\frac1V-\frac1{2k}\Bigr),\qquad
 \Phi^*=\ell\ \text{on }(0,2k),\qquad\Phi^*=\Phi\ \text{on }[2k,V_0).
\]
There is a constant $C$, depending on $V_{\rm in}$, $B$ and the
parameters only, such that every schedule with ceiling $B$ satisfies
$\int_0^H\pi\,dt\le\int_0^H\Phi^*(V)\,dt+C$ for all $H>0$.
\end{lemma}

\begin{proof}
Put $W(V)=\ln(V/2k)-V/(2k)+1$ on $(0,2k)$ and $W=0$ above, so $W\le0$.
Put $U(V)=\int_{2k}^V\sz(1-\sqrt{2k/u})/(2\sqrt{A(u)})\,du$ on
$[2k,V_0)$ and $U=0$ below, so $U\ge0$. Both are continuously
differentiable, with $U'(2k)=W'(2k)=0$. We claim that almost everywhere
\[
 \pi\le\Phi^*(V)-\frac{d}{dt}U(V)+\frac{\sz^2}{2B}\,\frac{d}{dt}W(V).
\]
For $V\ge2k$, maximising over $T>0$ gives
$\pi\le\sz s(1-\sqrt{2k/V})$, and
\[
 \sz s\Bigl(1-\sqrt{\tfrac{2k}{V}}\Bigr)-\Phi(V)+U'(V)\bigl(A(V)-s^2\bigr)
 =-\sz\Bigl(1-\sqrt{\tfrac{2k}{V}}\Bigr)
 \frac{(s-\sqrt{A(V)})^2}{2\sqrt{A(V)}}\le0 .
\]
For $V<2k$ the claim reads
$\pi\le-\frac{\sz^2s^2}{2B}\bigl(\frac1V-\frac1{2k}\bigr)$. The surplus
flow is concave in $T$, so its maximum over $(0,B]$ is attained at $T=B$
or at the unconstrained maximiser $\sz s/\sqrt{2kV}$ if that is below
$B$. At $T=B$ the difference of the right and left sides equals
$(\sz s-2kB)^2/(4kB)\ge0$. In the other case put $y=\sqrt{2k/V}>1$; the
maximal value is $\sz s(1-y)$, the claim is $\sz s\le4kB/(1+y)$, and
this follows from $\sz s<2kB/y$ and $y\ge1$. Integrate the claim over
$[0,H]$ and use $U(V_H)\ge0$, $W(V_H)\le0$; one may take
$C=U(V_{\rm in})-\sz^2W(V_{\rm in})/(2B)$.
\end{proof}

On $(0,2k)$ the function $\ell$ is the branch $H_l$ of
Proposition~\ref{fr2:P:HB}, and $\Phi^*\ge H_B$. Lemma~\ref{ca:lem:storage}
is thus a weaker form of Corollary~\ref{fr2:C:det} with explicit storage
functions; it suffices for the asymptotics.

\begin{theorem}[ceiling rate]\label{ca:thm:ceiling}
Uniformly for $w$ in compact subsets of $(0,1)$, as $B\to\infty$,
\[
 \sqrt B\,\ell_t\,\mathcal E(B,w)=(1-w)\,C_0+O(B^{-1/2}).
\]
\end{theorem}

\begin{proof}
Let $d=C_0/\sqrt B$ and $F=wF_t$, so that $\ell_twV_t=F$.

\emph{Lower bound.} Let $0\le m\le1$. By Lemma~\ref{ca:lem:storage},
$\ell_t\bar V_H\ge m\bar\pi_H-mC/H
+\inf_V(\ell_tV-m\Phi^*(V))$, so funding gives
\[
 \liminf_{H\to\infty}\ell_t\bar V_H\ge
 mF+\inf_{0<V<V_0}\bigl(\ell_tV-m\Phi^*(V)\bigr).
\]
Take $m=1-\beta$ with $\beta=d/F_t$. On $[2k,V_0)$ the function
$f_\beta(V)=\ell_tV-(1-\beta)\Phi(V)$ is strictly convex with
$f_\beta(V_t)=\beta F_t$ and $f_\beta'(V_t)=\beta\ell_t>0$. Its minimiser
therefore lies to the left of $V_t$ at distance $O(\beta)$, because
$\Phi''(V_t)<0$, and
$\min f_\beta\ge\beta F_t-O(\beta^2)=d-O(1/B)$. On $(0,2k)$,
\[
 \ell_tV-(1-\beta)\ell(V)\ge\ell_tV+\frac{(1-\beta)\sz^2\Sigma}{2BV}
 -\frac{\sz^2}{B}\Bigl(a+\frac{\Sigma}{4k}\Bigr)
 \ge d\sqrt{1-\beta}-O(1/B)=d-O(1/B).
\]
Adding $mF-F=-\beta F=-wd$ to either branch gives
$\liminf\ell_t\bar V_H-F\ge(1-w)d-O(1/B)$.

\emph{Upper bound.} Let $u=\sz\sqrt{\Sigma/(2\ell_tB)}$, the minimiser
of $\ell_tV+\sz^2\Sigma/(2BV)$, and
$p_0=(F_t-F)/(F_t-\ell(u))$. Then $\ell_tu-\ell(u)=d+O(1/B)$, and the
two-point mixture of $u$ with weight $p_0$ and surplus $\ell(u)$ and of
$V_t$ with surplus $F_t$ has mean surplus $F$ and
\[
 \ell_t\bar V-F=p_0\bigl(\ell_tu-\ell(u)\bigr)\le(1-w)\bigl(d+O(1/B)\bigr),
\]
because $\ell(u)<0$ gives $p_0\le1-w$. It remains to realise the mixture
by schedules, with slack. Take $B$ large and the weight
$p=p_0-1/B$ on the low state. At the low state use cycles on
$[u,u+h]$: rise with $s=T=0$, and fall with $s=2kB/\sz$ and $T=B$,
which is possible because $s^2>\Sigma$ for large $B$. As $h\downarrow0$
the share of time spent falling tends to $A(u)/s^2=\sz^2A(u)/(4k^2B^2)$;
the surplus flow while falling is $kB(1-2k/V)$, so the average surplus
tends to $\ell(u)$. At the high state dwell at $V_t$ with
$s=\sqrt{A(V_t)}$ and $T=\sz s/\sqrt{2kV_t}\le B$, which earns $F_t$.
Connect the two states by one rise with $s=T=0$ and one fall with
$s=2kB/\sz$, $T=B$. Repeat this block periodically, with $h$ small and
with blocks so long that the connections and the initial leg from
$V_{\rm in}$ are negligible. The average surplus then exceeds $F$, by a
margin of order $1/B$, and $\ell_t\bar V$ is within $O(1/B)$ of the
mixture value. All estimates are uniform for $w$ in compact subsets of
$(0,1)$.
\end{proof}

\begin{theorem}[boundary layer]\label{ca:thm:layer}
Let $c\ge0$, $c_*=C_0/D_2$ and $z=\min(c,c_*)$. Then, uniformly for $c$
in compact subsets of $[0,\infty)$,
\[
 \lim_{B\to\infty}B\,\ell_t\,\mathcal E\bigl(B,1-cB^{-1/2}\bigr)
 =\tfrac12D_2z^2+(c-z)C_0 .
\]
\end{theorem}

\begin{proof}
Let $\epsilon=B^{-1/2}$, $w=1-c\epsilon$ and $F=wF_t$.

\emph{Lower bound.} In the dual inequality of the previous proof take
$\beta=\alpha\epsilon$ with $0\le\alpha<C_0/F_t$. On $[2k,V_0)$ the
minimum of $f_\beta$ is
$\beta F_t-\beta^2\ell_t^2/(2|\Phi''(V_t)|)+O(\beta^3)$, so this branch
gives, after adding $mF-F=-\beta F$,
\[
 \Bigl(\alpha cF_t-\frac{\alpha^2\ell_t^2}{2|\Phi''(V_t)|}+o(1)\Bigr)\epsilon^2
 =\Bigl(cy-\frac{y^2}{2D_2}+o(1)\Bigr)\epsilon^2,\qquad y=\alpha F_t,
\]
since $\ell_t^2/|\Phi''(V_t)|=F_t^2/D_2$. The branch $(0,2k)$ gives
$(C_0-\alpha F_t)\epsilon+O(\epsilon^2)$, which is positive and of larger
order, so the first branch is the minimum for large $B$. The supremum of
$cy-y^2/(2D_2)$ over $0\le y<C_0$ is the right side of the theorem.

\emph{Upper bound.} Let $v\le V_t$ solve $\Phi(v)=F_t(1-z\epsilon)$ and
mix the low state $u$ of the previous proof, with weight
$p=F_t(c-z)\epsilon/(\Phi(v)-\ell(u))$, with a dwell at $v$. Then
$v=V_t(1-z\epsilon+O(\epsilon^2))$, $p=(c-z)\epsilon+O(\epsilon^2)$, the mean
surplus is $F$, and
\[
 \ell_t\bar V-F=p\bigl(\ell_tu-\ell(u)\bigr)+(1-p)\bigl(\ell_tv-\Phi(v)\bigr)
 =\bigl(\tfrac12D_2z^2+(c-z)C_0\bigr)\epsilon^2+o(\epsilon^2).
\]
Realise the mixture as before, with a slack of order $\epsilon^3$. If
$p=0$ there is nothing to mix: the dwell at $v$ earns exactly $F$.
\end{proof}

\begin{remark}\label{ca:rem:layer}
Theorem~\ref{ca:thm:layer} is a statement about the limit. It does not
say that a constant dwell is optimal at a finite ceiling when
$c\le c_*$, and the switching points at finite $B$ are not determined
here.
\end{remark}

\section{Publicly observed capacities}\label{ca:sec:obs}

In the linear game of Chapter~\ref{sec:cap} capacities are committed
privately: a deviation in capacity leaves the rivals' rules and the
price rule unchanged. This section treats the other polar case. The $N$
insiders commit to constant capacities $T_i\ge0$ that are observed
before trading, and the continuation after every capacity vector is the
stationary linear equilibrium for that vector. The continuation
equilibrium exists and is unique (Theorem~\ref{ca:thm:cont}). For a
Brownian fundamental ($a=0$) the payoff of a deviating insider is
strictly unimodal in its capacity against every rival profile, the
symmetric equilibrium of the capacity stage is unique and explicit, and
for two insiders it is the only pure equilibrium with both active
(Theorem~\ref{ca:thm:obs}). Observability raises the pricing-error
variance by the factor $1+1/(2N(N-1))$ and raises profits. The
continuation is restricted to stationary linear Markov equilibria;
asymmetric equilibria of the capacity stage for $N\ge3$ and the global
best response for $a>0$ are open.

The market is the Gaussian market of Chapter~\ref{sec:cap} with
$d\mu=-a\mu\,dt+\sqrt\Sigma\,dW$, execution cost $x_i^2/(2T_i)$ and rent
$kT_i$. In a stationary linear Markov profile $x_i=\beta_ie$ and the
price has impact $\lambda$. An insider with $T_i=0$ is inactive and
earns zero. Write $C=\sz\sqrt\Sigma$ and
\[
 \phi(r)=1+r-\sqrt{1+r^2},\qquad R(z)=\frac{z(2-z)}{2(1-z)} .
\]
The function $\phi$ is increasing and strictly concave from $[0,\infty)$
onto $[0,1)$, and it is the inverse of $R:[0,1)\to[0,\infty)$.

\begin{theorem}[continuation equilibrium]\label{ca:thm:cont}
For every capacity vector with at least one active insider if $a>0$, or
at least two if $a=0$, there is exactly one stationary linear Markov
continuation equilibrium with $\lambda>0$. Its variance is the unique
root in $(0,V_0)$ of
\begin{equation}\label{ca:eq:cont}
 \sum_i\phi\bigl(T_i\,\mathsf H(V)\bigr)=\psi(V),\qquad
 \mathsf H(V)=\frac{V\sqrt{\Sigma-2aV}}{\sz(\Sigma-aV)},\quad
 \psi(V)=\frac{\Sigma-2aV}{\Sigma-aV}.
\end{equation}
With one active insider and $a=0$ there is none.
\end{theorem}

\begin{proof}
Let $d_i=a+\lambda\sum_{j\ne i}\beta_j$. Against the rivals' rules and
the price rule, a slope $\beta$ gives the stationary variance
$(\Sigma+\lambda^2\sz^2)/(2(d_i+\lambda\beta))$ and a payoff whose
derivative in $\beta$ has the sign of
$d_i(1-\beta/T_i)-\lambda\beta^2/(2T_i)$, which decreases in $\beta$. The
best linear response is therefore the positive root of
\[
 T_i=\beta_i+\frac{\lambda\beta_i^2}{2d_i},
\]
and by Theorem~\ref{ad:thm:A} it is optimal among all adapted order
rates. Bayesian pricing gives $\lambda^2\sz^2=\Sigma-2aV$ and
$\sum_i\beta_i=\lambda\sz^2/V$. Put
$z_i=\lambda\beta_i/(a+\lambda\sum_j\beta_j)\in[0,1)$. Then
$d_i=(a+\lambda\sum_j\beta_j)(1-z_i)$, the best-response relation
becomes $T_i\mathsf H(V)=R(z_i)$, that is
$z_i=\phi(T_i\mathsf H(V))$, and $\sum_iz_i=\psi(V)$. Conversely a root
$V$ of \eqref{ca:eq:cont} determines $\lambda$, the $z_i$ and the
$\beta_i$.

Let $a>0$. The ratio $\alpha_i=T_i\mathsf H/\psi=T_iV/(\sz\sqrt{\Sigma-2aV})$
increases in $V$, $\psi'<0$, and with $r_i=T_i\mathsf H(V)$
\[
 \frac{d}{dV}\frac{\phi(r_i)}{\psi}=\phi'(r_i)\alpha_i'
 -\frac{\psi'}{\psi^2}\bigl(\phi(r_i)-r_i\phi'(r_i)\bigr)>0
\]
for an active insider, by concavity of $\phi$ and $\phi(0)=0$. The sum
$\sum_i\phi(r_i)/\psi$ runs from $0$ at $V=0$ to $\infty$ at $V=V_0$, so
it equals $1$ exactly once. For $a=0$ one has $\mathsf H=V/C$ and
$\psi=1$, and $\sum_i\phi(T_iV/C)$ increases from $0$ to the number of
active insiders, which exceeds $1$ only if there are at least two.
\end{proof}

At $a=0$ let $z\in(0,1)$ be the share $\beta_1/\sum_j\beta_j$ of a chosen
insider. Then $T_1V/C=R(z)$, $\lambda=\sqrt\Sigma/\sz$, and that
insider's profit $\beta_1V-\beta_1^2V/(2T_1)-kT_1$ is
\begin{equation}\label{ca:eq:share}
 \Pi_1=\frac{Cz}{2-z}-kT_1 .
\end{equation}

\begin{theorem}[global best response and symmetric equilibrium at $a=0$]
\label{ca:thm:obs}
Let $a=0$.
\begin{enumerate}
\item[(1)] For every rival profile with at least one active rival,
 $\Pi_1$ is strictly unimodal in $T_1>0$: its derivative changes sign at
 most once, from positive to negative. A critical point is therefore
 the unique global maximiser over $T_1>0$.
\item[(2)] For every $N\ge2$ there is exactly one symmetric equilibrium
 of the capacity stage with all insiders active. Its variance and
 profit per insider are
 \[
  V_B=\frac{k(2N-1)^2(2N^2-2N+1)}{4N(N-1)^3},\qquad
  \Pi_B=\frac{C}{2N^2-2N+1},
 \]
 and its price impact is $\sqrt\Sigma/\sz$.
\item[(3)] With privately committed capacities, as in
 Chapter~\ref{sec:cap}, the symmetric values are
 $V_A=k(2N-1)^2/(2(N-1)^2)$ and $\Pi_A=C/(N(2N-1))$. Hence
 \[
  \frac{V_B}{V_A}=1+\frac{1}{2N(N-1)},\qquad
  \frac{T_B}{T_A}=\frac{V_A}{V_B},\qquad\Pi_B>\Pi_A .
 \]
\item[(4)] For $N=2$ the symmetric equilibrium is the only pure
 equilibrium of the capacity stage with both insiders active.
\end{enumerate}
In (2) and (4) a deviation to $T_1=0$ is assigned the payoff zero; for
$N=2$ it leaves a single active insider, for whom
Theorem~\ref{ca:thm:cont} gives no continuation.
\end{theorem}

\begin{proof}
(1) Put $u=1/V$. By \eqref{ca:eq:cont} the continuation satisfies
$h(u)=1-z$ with $h(u)=\sum_{j\ne1}\phi(T_j/(Cu))$. The function $h$ is
strictly decreasing and strictly convex: with $r=b/u$ the second
derivative of $\phi(b/u)$ in $u$ equals
$(b/u^3)(2\phi'(r)+r\phi''(r))$, and
\[
 2\phi'(r)+r\phi''(r)
 =\frac{2(1+r^2)^{3/2}-2r^3-3r}{(1+r^2)^{3/2}}>0,
\]
because $4(1+r^2)^3-(2r^3+3r)^2=4+3r^2$. Hence $u(z)=h^{-1}(1-z)$ is
positive, increasing and convex on $(0,1)$. By $T_1V/C=R(z)$ one has
$T_1=CR(z)u(z)$, an increasing bijection of $(0,1)$ onto $(0,\infty)$,
and by \eqref{ca:eq:share}
\[
 \frac{(2-z)^2}{C}\,\frac{d\Pi_1}{dz}
 =2-k\Bigl[(2-z)^2R'(z)\,u(z)+(2-z)^2R(z)\,u'(z)\Bigr].
\]
Both $(2-z)^2R(z)$ and $(2-z)^2R'(z)$ increase on $(0,1)$. For the
first, the logarithmic derivative of $z(2-z)^3/(1-z)$ has numerator
$2-4z+3z^2>0$. For the second, with $y=1-z$ one has
$R'(z)=(1+y^2)/(2y^2)$ and
$\frac{d}{dy}\bigl[(1+y)^2(1+y^2)/(2y^2)\bigr]=(1+y)(y^3-1)/y^3<0$. Since
$u$ and $u'$ are positive and nondecreasing, the bracket is strictly
increasing in $z$.

(2) At a symmetric profile $z=1/N$. Differentiating $h(u(z))=1-z$ and
using $\phi'(R(z))=1/R'(z)$ gives $u'=uR'(z)/((N-1)R(z))$ there, so the
first-order condition is
\[
 V=\frac k2\,(2-z)^2R'(z)\,\frac{N}{N-1},\qquad z=\frac1N,
\]
which is $V_B$; the capacity is then $T_B=CR(1/N)/V_B$, and
\eqref{ca:eq:share} gives $\Pi_B$. By (1) the critical point is the
global maximiser over $T_1>0$, and $\Pi_B>0$.

(3) With the rivals' rules and the price rule fixed,
$\partial\Pi_i/\partial T_i=\beta_i^2V/(2T_i^2)-k=0$, and
$\beta_i/T_i=z/R(z)=2(1-z)/(2-z)$ at $z=1/N$. These are the values of the
entry staircase corollary of Chapter~\ref{sec:cap}. The ratios follow,
and $2N^2-2N+1<N(2N-1)$ for $N>1$.

(4) Let $N=2$ and let $w$ be the rival's share, so $z=1-w$. As in (2),
$u'/u=R'(w)/R(w)$, and the first-order condition of an insider reads
\[
 \frac{2V}{k}=G(w),\qquad
 G(w)=\frac{(1+w)^2(w^2-w+4)}{2w^2(2-w)} .
\]
The two insiders face the same $V$, and their rivals' shares are $w$ and
$1-w$. Since $w^2-w+4$ is symmetric about $\tfrac12$, the equation
$G(w)=G(1-w)$ reduces to $(1+w)^3(1-w)^2=w^2(2-w)^3$, and the difference
of the two sides factors as
\[
 (1-2w)\bigl(1+3w-4w^2+2w^3-w^4\bigr),\qquad
 1+3w-4w^2+2w^3-w^4=1+w(1-w)\bigl((w-\tfrac12)^2+\tfrac{11}{4}\bigr).
\]
The second factor is at least $1$ on $[0,1]$, so $w=\tfrac12$, the
capacities are equal, and the profile is the one in (2).
\end{proof}

\begin{proposition}[one insider]\label{ca:prop:one}
Let $a>0$ and $N=1$. The first-order condition for the capacity is the
same whether the capacity is observed or not. Its solution is the
monopoly variance $V_1$ of Chapter~\ref{sec:cap}. Global optimality of
this critical point when the capacity is observed is not proved here.
\end{proposition}

\begin{proof}
With slope $\beta$ and impact $\lambda$ the stationary variance is
$V(\beta,\lambda)=(\Sigma+\lambda^2\sz^2)/(2(a+\lambda\beta))$ and the
payoff is $(\beta-\beta^2/(2T))V(\beta,\lambda)-kT$. When the capacity is
observed, $\beta$ and $\lambda$ respond to $T$. The response of $\beta$
has no first-order effect because $\beta$ is optimal given $\lambda$ and
$T$. The response of $\lambda$ has none because
\[
 \frac{\partial V}{\partial\lambda}
 =\frac{\lambda\sz^2-\beta V}{a+\lambda\beta}
\]
vanishes on the Bayesian relation $\lambda\sz^2=\beta V$. The total
derivative in $T$ is therefore the partial derivative with $\beta$ and
$\lambda$ fixed.
\end{proof}

\section{Law II under causal feedback without filter regularity}
\label{ca:sec:ent}

The uncertainty relation \eqref{eq:lawtwo-entropy} of
Chapter~\ref{sec:mu} is derived under a filter-regularity assumption: a
posterior density, an entropy It\^o formula and finite initial entropy.
Appendix~\ref{app:filter_reg} proves that assumption for bounded
nonlinear order flow. For a scalar Ornstein--Uhlenbeck fundamental this
section proves the relation, in a finite-horizon form with an explicit
remainder, for every order rate that is a causal functional of the
fundamental, of private signals and of the public record
(Theorem~\ref{ca:thm:ent}). No density, no regularity of the filter and
no finite initial entropy is needed: the initial law may be singular,
and the conditional variance need not be continuous in time. The
hypotheses are two conditions on filtrations, which state that the
strategy does not anticipate the noise or the shocks of the fundamental.
The proof combines the mutual-information identity for the white
Gaussian channel with feedback of \citet{kadotazakaiziv1971} with
de Bruijn's identity \citep{stam1959}. The statement is in expectation;
the pathwise balance of Chapter~\ref{ch:mechanism-fragility} is not
obtained in this way, and the vector case is not treated.

Let $d\mu=-a\mu\,dt+\sqrt\Sigma\,dW$ with $a\ge0$, $\Sigma>0$ and
$\E\mu_0^2<\infty$. As in Chapter~\ref{sec:mu} there is a public record
$dD=\sqrt\rho\,\mu\,dt+dB^D$ with $\rho\ge0$. Put
\[
 Y=(Q/\sz,\,D),\qquad\xi=(x/\sz,\,\sqrt\rho\,\mu),\qquad
 dY=\xi\,dt+d\tilde B,
\]
$\mathcal G_t=\sigma(Y_s,s\le t)$ and $v_t=\Var(\mu_t\mid\mathcal G_t)$.
Let $\mathcal L_t$ be the $\sigma$-field generated by the paths of
$\mu$, of $W$ and of any private signal up to time $t$, and
$\mathcal L=\mathcal L_H$ for a horizon $H>0$.

\begin{assumption}[causal feedback]\label{ca:ass:two}
\begin{enumerate}
\item[(i)] $\xi_t$ is a measurable function of
 $(\mathcal L_t,Y_{[0,t]})$, jointly measurable in time.
\item[(ii)] $(W,\tilde B)$ is a Brownian motion for the filtration
 generated by $(\mathcal L_t,Y_{[0,t]})$.
\item[(iii)] $\tilde B$ is a Brownian motion for the filtration generated
 by $(\mathcal L,Y_{[0,t]})$.
\item[(iv)] $\E\int_0^H|\xi_t|^2\,dt<\infty$.
\end{enumerate}
\end{assumption}

Condition (iii) says that the observation noise is independent of the
whole private record. It does not exclude a strategy that transmits
future shocks of the fundamental; condition (ii) does. A private signal
that reveals the fundamental with a lead satisfies (i), (iii) and (iv)
and violates (ii), and the conclusion below then fails, because the
public error is a smoothing error and not a filtering error.

\begin{theorem}[finite-horizon floor]\label{ca:thm:ent}
Let Assumption~\ref{ca:ass:two} hold on $[0,H]$, and put
$\bar V_H=H^{-1}\int_0^H\E v_t\,dt$, $\tilde x=x-\E[x\mid\mathcal G]$ and
$V_{\rm in}=\Var\mu_0$. Then for every $\varepsilon>0$
\begin{equation}\label{ca:eq:ent}
 \frac1{\sz^2H}\int_0^H\E\tilde x_t^2\,dt+\rho\bar V_H
 \ \ge\ \frac{\Sigma-2a\bar V_H}{\bar V_H+\varepsilon}
 -\frac1H\ln\Bigl(1+\frac{V_{\rm in}+\Sigma H}{\varepsilon}\Bigr).
\end{equation}
Consequently, if the assumption holds on every horizon, then along
horizons with $\bar V_H\to V$
\[
 \liminf_{H\to\infty}\frac1H\int_0^H\E\tilde x_t^2\,dt
 \ \ge\ \sz^2\,\frac{\Sigma-2aV-\rho V^2}{V},
\]
where the right side is read as $+\infty$ if $V=0$.
\end{theorem}

In the notation of Chapter~\ref{sec:mu} with $d=1$, the limit statement
is $\Sigma\le V(2a+\rho V+J)$, which is \eqref{eq:lawtwo-entropy} without
the entropy term.

\begin{proof}
Let $Z$ be a standard normal variable independent of everything else,
$\mu^\varepsilon_t=\mu_t+\sqrt\varepsilon\,Z$, and let
$g(t)=\ent(\mu^\varepsilon_t\mid\mathcal G_t)$ be the conditional
differential entropy. Since conditioning reduces entropy and the normal
law maximises it at given variance,
\[
 \tfrac12\ln(2\pi e\varepsilon)\le g(t)
 \le\tfrac12\ln\bigl(2\pi e(\E v_t+\varepsilon)\bigr),\qquad
 \E v_t\le\Var\mu_t\le V_{\rm in}+\Sigma t .
\]
Fix $\delta\in(0,H)$ and $t\in[0,H-\delta]$. First,
\[
 g(t+\delta)=\ent(\mu^\varepsilon_{t+\delta}\mid\mathcal G_t)
 -I\bigl(\mu^\varepsilon_{t+\delta};Y_{[t,t+\delta]}\mid\mathcal G_t\bigr).
\]
The variable $\mu^\varepsilon_{t+\delta}$ is a function of $\mathcal L$ and
$Z$. By the data-processing inequality and the mutual-information
identity for the white Gaussian channel with feedback
\citep{kadotazakaiziv1971}, which uses (i), (iii) and (iv),
\[
 I\bigl(\mu^\varepsilon_{t+\delta};Y_{[t,t+\delta]}\mid\mathcal G_t\bigr)
 \le I\bigl(\mathcal L;Y_{[t,t+\delta]}\mid\mathcal G_t\bigr)
 =\tfrac12\int_t^{t+\delta}\E\bigl|\xi_r-\E[\xi_r\mid\mathcal G_r]\bigr|^2dr .
\]
Second, by (ii) the increment of $W$ after $t$ is independent of
$(\mu_t,\mathcal G_t)$. Given $\mathcal G_t$, the variable
$e^{a\delta}\mu^\varepsilon_{t+\delta}$ therefore has the law of
$\mu_t+\sqrt{\varepsilon_\delta}\,Z$, where
$\varepsilon_\delta=e^{2a\delta}\varepsilon+\Sigma(e^{2a\delta}-1)/(2a)$, read
as $\varepsilon+\Sigma\delta$ if $a=0$. De Bruijn's identity, applied to
the conditional law of $\mu_t$, and the bound of Fisher information
below by the inverse variance give
\[
 \ent(\mu^\varepsilon_{t+\delta}\mid\mathcal G_t)-g(t)
 \ge-a\delta+\tfrac12\,\E\ln\frac{v_t+\varepsilon_\delta}{v_t+\varepsilon}
 \ge-a\delta+\tfrac12\ln\Bigl(1+
 \frac{\varepsilon_\delta-\varepsilon}{\E v_t+\varepsilon}\Bigr),
\]
the last step by convexity in $v_t$. Combine the two estimates and
integrate over $t\in[0,H-\delta]$. The left side telescopes to
$\int_{H-\delta}^Hg-\int_0^\delta g$, which is at most
$\tfrac\delta2\ln(1+(V_{\rm in}+\Sigma H)/\varepsilon)$. On the right, the
double integral of the channel term is at most
$\tfrac\delta2\int_0^H\E|\xi-\E[\xi\mid\mathcal G]|^2$, and Jensen's
inequality in time applies to the convex function
$v\mapsto\ln(1+(\varepsilon_\delta-\varepsilon)/(v+\varepsilon))$. Divide by
$\delta H/2$ and let $\delta\downarrow0$. Since
$(\varepsilon_\delta-\varepsilon)/\delta\to\Sigma+2a\varepsilon$ and
$-2a+(\Sigma+2a\varepsilon)/(\bar V_H+\varepsilon)
=(\Sigma-2a\bar V_H)/(\bar V_H+\varepsilon)$, this gives
\eqref{ca:eq:ent}, because
$\E|\xi-\E[\xi\mid\mathcal G]|^2=\E\tilde x^2/\sz^2+\rho\,\E v$. The limit
statement follows by letting $H\to\infty$ and then
$\varepsilon\downarrow0$.
\end{proof}

\section{Collapse, welfare and policy}\label{ca:sec:welfare}

Chapter~\ref{sec:cap} shows that activity collapses once the fixed
charge exceeds $F_c$, and that a slope mandate can implement the lower
root $v^*(F)$. This section asks when it is worth paying to keep the
market alive. The welfare criterion is assumed and not derived:
precision is valued at a constant rate, and transfers carry an excess
cost. Under it, a rescue at the collapse threshold pays if and only if
the value of precision exceeds an explicit threshold $\omega_c$
(Proposition~\ref{ca:prop:rescue}); on the committed lower branch the
marginal return of a subsidy diverges at the fold, with a sign decided
by $\omega_c/2$ (Proposition~\ref{ca:prop:branch}); a self-financing
capacity tax cannot rescue (Proposition~\ref{ca:prop:tax}); with $N$
insiders the threshold falls with $N$
(Proposition~\ref{ca:prop:social}); and the planner's threshold
$\omega_{FB}$ is at most $3\sqrt3/8$ of $\omega_c$
(Theorem~\ref{ca:thm:planner}).

One asset is traded, with $a>0$, $\Sigma>4ak$ and a fixed participation
cost $F$. Put
\[
 V_0=\frac{\Sigma}{2a},\qquad\vartheta=\Bigl(\frac{4ak}{\Sigma}\Bigr)^{1/3}
 \in(0,1),\qquad c(V)=\sz\sqrt{\Sigma-2aV},\qquad
 \Phi(V)=c(V)\Bigl(1-\sqrt{2k/V}\Bigr).
\]
By Chapter~\ref{sec:cap}, $\Phi$ is maximal at $V_1=\vartheta V_0$ with
value $F_c=\sz\sqrt\Sigma\,(1-\vartheta)^{3/2}$, a single insider settles
at $V_1$, and the maximising capacity is
\[
 T^*(k)=\frac{c(V_1)}{\sqrt{2kV_1}}
 =\frac{2a\sz\sqrt{1-\vartheta}}{\sqrt\Sigma\,\vartheta^2},
 \qquad\frac{dF_c}{dk}=-T^*(k),
\]
the last by the envelope theorem. The trading and capacity cost of
holding the variance $V$ is $C_r(V)=c(V)\sqrt{2k/V}=c(V)-\Phi(V)$.

\begin{assumption}[welfare criterion]\label{ca:ass:welfare}
Welfare per unit time is
\[
 \mathcal W=\omega\,(V_0-V)-C_r(V)-F-\zeta s
\]
when the market is active with variance $V$ and receives a subsidy
$s\ge0$, and $\mathcal W=0$ when it is inactive. Here $\omega>0$ is the
value of a unit of precision and $\zeta\ge0$ the excess cost of public
funds.
\end{assumption}

\begin{proposition}[rescue threshold]\label{ca:prop:rescue}
If $F>F_c$ the market is inactive. The subsidy $s=F-F_c$ restores
activity at $V_1$ and changes welfare by
$\omega(V_0-V_1)-C_r(V_1)-F-\zeta(F-F_c)$. This is positive for all $F$
sufficiently close to $F_c$ if and only if
\[
 \omega>\omega_c:=\frac{c(V_1)}{V_0-V_1}=\sz\sqrt{\frac{2a}{V_0-V_1}} .
\]
\end{proposition}

\begin{proof}
$F_c+C_r(V_1)=c(V_1)$, so the change equals
$\omega(V_0-V_1)-c(V_1)-(1+\zeta)(F-F_c)$, and
$c(V_1)^2=2a\sz^2(V_0-V_1)$.
\end{proof}

\begin{proposition}[committed lower branch]\label{ca:prop:branch}
Suppose that a planner can select the lower root $v(F)\in(2k,V_1)$ of
$\Phi(v)=F$, and that a subsidy $s$ moves the market to $v(F-s)$. Then
\[
 \frac{d\mathcal W}{ds}=\frac{\omega+C_r'(v)}{\Phi'(v)}-\zeta,\qquad
 v=v(F-s).
\]
As $v\uparrow V_1$ this tends to $+\infty$ if $\omega>\omega_c/2$ and to
$-\infty$ if $\omega<\omega_c/2$.
\end{proposition}

\begin{proof}
Implicit differentiation gives $dv/ds=-1/\Phi'(v)$ with $\Phi'>0$ on
the lower branch and $\Phi'(V_1)=0$. Further
$C_r'(V_1)=c'(V_1)=-a\sz^2/c(V_1)=-\omega_c/2$.
\end{proof}

\begin{proposition}[a self-financing capacity tax cannot rescue]
\label{ca:prop:tax}
Tax capacity at a rate $\tau>0$ with $\Sigma>4ak(1+\tau)$, and return
the revenue as a transfer that the insider takes as given. The largest
fixed cost that can then be covered,
\[
 h(\tau)=F_c\bigl(k(1+\tau)\bigr)+\tau k\,T^*\bigl(k(1+\tau)\bigr),
\]
satisfies $h(\tau)<F_c(k)$.
\end{proposition}

\begin{proof}
By $dF_c/dk=-T^*$,
$h'(\tau)=\tau k^2\,(T^*)'(k(1+\tau))$, and $T^*$ decreases in the price
of capacity because $\vartheta$ increases in it. Hence $h'<0$ and
$h(0)=F_c(k)$.
\end{proof}

\begin{proposition}[social thresholds with $N$ insiders]
\label{ca:prop:social}
Let $V_N$ be the equilibrium variance of $N$ symmetric insiders with
privately committed capacities (Chapter~\ref{sec:cap}), and let $F$ be
the aggregate fixed cost. Then $V_N$ decreases strictly in $N$ to $2k$,
and the largest covered fixed cost $\Phi(V_N)$ decreases strictly from
$F_c$ to $0$. For $F>\Phi(V_N)$, keeping the market alive by the least
subsidy $F-\Phi(V_N)$ is at least as good as closure if and only if
\[
 F\le\Phi(V_N)+\frac{\omega(V_0-V_N)-c(V_N)}{1+\zeta}.
\]
Such $F$ exist if and only if $\omega>\sz\sqrt{2a/(V_0-V_N)}$, a
threshold that decreases strictly in $N$.
\end{proposition}

\begin{proof}
$V_N$ is the unique root of
$\sqrt{V/2k}=1+q/(2(Na+(N-1)q))$ with $q=(\Sigma-2aV)/V$; the left side
increases in $V$, and the right side decreases in $V$ and strictly in
$N$. The envelope $\Phi$ increases on $[2k,V_1]$. With the least
subsidy, welfare is
$\omega(V_0-V_N)-C_r(V_N)-F-\zeta(F-\Phi(V_N))
=[\omega(V_0-V_N)-c(V_N)]-(1+\zeta)(F-\Phi(V_N))$, and
$c(V)/(V_0-V)=\sz\sqrt{2a/(V_0-V)}$ increases in $V$.
\end{proof}

\begin{theorem}[planner]\label{ca:thm:planner}
Let $S(V)=\omega(V_0-V)-C_r(V)$ on $(0,V_0]$. The cost $C_r$ is
decreasing, convex on $(0,3V_0/4)$ and concave on $(3V_0/4,V_0)$, and
$S$ takes a positive value if and only if
\[
 \omega>\omega_{FB}:=\frac{2\sz\sqrt{4ak}}{V_0}.
\]
In that case the maximiser of $S$ is unique and lies below $V_0/2$. For
all parameters,
\[
 \frac{\omega_{FB}}{\omega_c}=2\vartheta^{3/2}\sqrt{1-\vartheta}
 \le\frac{3\sqrt3}{8}<1 .
\]
\end{theorem}

\begin{proof}
With $K=\sz\sqrt{4ak}$ one has $C_r(V)=K\sqrt{V_0/V-1}$,
\[
 C_r'(V)=-\frac{KV_0}{2V^{3/2}\sqrt{V_0-V}},\qquad
 C_r''(V)=\frac{KV_0\,(3V_0-4V)}{4V^{5/2}(V_0-V)^{3/2}}.
\]
For $V<V_0$, $S(V)>0$ exactly when $\omega\sqrt{V(V_0-V)}>K$, which is
possible if and only if $\omega V_0/2>K$. Let $\omega>\omega_{FB}$. Then
$S'(V_0/2)=\omega_{FB}-\omega<0$, $S'(0+)=+\infty$ and $S'$ decreases on
$(0,3V_0/4)$, so $S$ has a unique critical point $V^*<V_0/2$ there, a
maximum with $S(V^*)\ge S(V_0/2)>0$. On $[3V_0/4,V_0]$ the function $S$
is convex, so it is at most $\max\{S(3V_0/4),S(V_0)\}<S(V^*)$, as
$S(V_0)=0$. The ratio follows from $2k/V_0=\vartheta^3$ and
$V_0-V_1=V_0(1-\vartheta)$, and $\vartheta^3(1-\vartheta)$ is maximal at
$\vartheta=3/4$.
\end{proof}

\begin{remark}\label{ca:rem:monopoly}
The gross surplus of the single insider's equilibrium, $S(V_1)$, is
negative exactly when $\omega<\vartheta\omega_c$, because
$C_r(V_1)=\vartheta c(V_1)$. For $\omega<\omega_c$ the net surplus
$S(V_1)-F$ is negative at the largest fixed cost $F=F_c$; it need not be
negative at smaller $F$.
\end{remark}

\section{Several assets: correlation, shared costs and contagion}
\label{ca:sec:multi}

This section extends the collapse of Chapter~\ref{sec:cap} to several
assets with correlated fundamentals. Each asset is traded by its own
insider on its own pricing error; strategies that trade one asset on
information about another are not considered, and the results are
confined to this class. Correlation of the fundamentals alone does not
transmit a collapse: at given intensities it lowers every error
variance, and no asset can earn more than the stand-alone maximum $F_c$
(Theorems~\ref{ca:thm:relief} and~\ref{ca:thm:eigen}). A collapse can
spread through a shared overhead (Proposition~\ref{ca:prop:overhead}) or
through a capacity cost with a negative cross term, for which
Theorem~\ref{ca:thm:synergy} gives the exact condition and
Corollary~\ref{ca:cor:three} a three-asset cascade. Equilibrium
existence with reoptimised intensities under correlation is not treated.

Let $\mu\in\mathbb R^n$ be an Ornstein--Uhlenbeck vector with common
rate $a>0$ and $d\langle\mu\rangle=\Sigma\,\mathsf R\,dt$, where
$\mathsf R$ is a correlation matrix and $\Sigma>4ak$. The order flows
have independent noises of intensity $\sz$. Asset $i$ is traded at the
rate $x_i=b_ie_i$ with $b_i\ge0$, and the market maker conditions on all
order flows. The error covariance $\mathsf V$ is the stabilising
solution of
\begin{equation}\label{ca:eq:care}
 -2a\mathsf V+\Sigma\mathsf R-\sz^{-2}\,\mathsf V\mathsf B^2\mathsf V=0,
 \qquad\mathsf B=\operatorname{diag}(b_1,\dots,b_n).
\end{equation}
With its capacity chosen optimally, asset $i$ earns
$b_i\mathsf V_{ii}(1-\sqrt{2k/\mathsf V_{ii}})$ if this is positive and it
participates, and otherwise $0$. Let $r(b)$ be the positive root of
$2av+b^2v^2/\sz^2=\Sigma$, the stand-alone variance at intensity $b$.

\begin{theorem}[correlation lowers the error variance]\label{ca:thm:relief}
For every intensity profile, $\mathsf V_{ii}\le r(b_i)$ and asset $i$
earns at most $\max\{0,\Phi(\mathsf V_{ii})\}\le F_c$, whatever the
equilibrium concept. For $n=2$, correlation $\rho\ne0$ and $b_1,b_2>0$ the inequality
$\mathsf V_{11}<r(b_1)$ is strict. At fixed intensities, the exit of
another asset does not decrease $\mathsf V_{ii}$.
\end{theorem}

\begin{proof}
The $(i,i)$ entry of \eqref{ca:eq:care} is
$2a\mathsf V_{ii}+\sz^{-2}\sum_jb_j^2\mathsf V_{ij}^2=\Sigma$. Dropping
the terms $j\ne i$ gives $\mathsf V_{ii}\le r(b_i)$ and
$b_i\mathsf V_{ii}\le c(\mathsf V_{ii})$, so a positive profit is at most
$c(\mathsf V_{ii})(1-\sqrt{2k/\mathsf V_{ii}})=\Phi(\mathsf V_{ii})$. For $n=2$ the
off-diagonal entry reads
$\mathsf V_{12}\,(2a+(b_1^2\mathsf V_{11}+b_2^2\mathsf V_{22})/\sz^2)
=\rho\Sigma$, so $\mathsf V_{12}\ne0$. The last claim is the monotonicity
of the conditional variance in the information set: an asset that exits
has $b_j=0$, and its order flow is then noise.
\end{proof}

\begin{theorem}[eigenmode decoupling]\label{ca:thm:eigen}
Let $b_i=b>0$ for all $i$ and
$\mathsf R=\sum_j\lambda_ju_ju_j^\top$ in an orthonormal basis. Then
$\mathsf V=\sum_jv(\lambda_j\Sigma)\,u_ju_j^\top$, where $v(S)$ is the
nonnegative root of $2av+b^2v^2/\sz^2=S$. In particular:
\begin{enumerate}
\item[(1)] for equicorrelation $\rho$ among three assets,
 $\mathsf V_{ii}=\tfrac13v(\Sigma(1+2\rho))+\tfrac23v(\Sigma(1-\rho))$;
\item[(2)] for the star with $\rho_{12}=\rho_{13}=\rho$, $\rho_{23}=0$
 and $0<|\rho|<1/\sqrt2$,
 \[
  \mathsf V_{\rm hub}
  =\tfrac12\bigl[v(\Sigma(1+\rho\sqrt2))+v(\Sigma(1-\rho\sqrt2))\bigr]
  <\mathsf V_{\rm leaf}=\tfrac12\mathsf V_{\rm hub}+\tfrac12v(\Sigma)
  <v(\Sigma);
 \]
\item[(3)] for two assets and a common intensity chosen to maximise the
 profit per asset, the maximal profit per asset decreases strictly in
 $|\rho|$ on $[0,1)$, from $F_c$ at $\rho=0$ to the limit $F_c/\sqrt2$
 as $|\rho|\to1$.
\end{enumerate}
\end{theorem}

\begin{proof}
For $\mathsf B=b\,\mathsf I$, equation \eqref{ca:eq:care} is solved by a
function of $\mathsf R$, eigenvalue by eigenvalue, and the root $v$ is
the stabilising one. The function
$v(S)=\sz^2(\sqrt{a^2+b^2S/\sz^2}-a)/b^2$ is strictly concave. (1) The
eigenvalues are $1+2\rho$, with eigenvector $(1,1,1)/\sqrt3$, and
$1-\rho$ twice. (2) The eigenvalues are $1$, with eigenvector
$(0,1,-1)/\sqrt2$, and $1\pm\rho\sqrt2$, with eigenvectors
$(1,\pm1/\sqrt2,\pm1/\sqrt2)/\sqrt2$; the inequalities are strict
concavity. (3) Here
$\mathsf V_{ii}=\tfrac12[v(\Sigma(1+\rho))+v(\Sigma(1-\rho))]$ decreases
strictly in $|\rho|$ at every fixed $b$, and the profit
$b(\mathsf V_{ii}-\sqrt{2k\mathsf V_{ii}})$ increases in $\mathsf V_{ii}$
wherever it is positive; comparing at the maximising intensity of the
larger $|\rho|$ gives the strict monotonicity. As $|\rho|\to1$,
$\mathsf V_{ii}\to v(2\Sigma)/2$, which is the stand-alone root
$r(\sqrt2\,b)$, so the profit tends to $1/\sqrt2$ times the stand-alone
profit at intensity $\sqrt2\,b$.
\end{proof}

\begin{proposition}[domino through a shared overhead]
\label{ca:prop:overhead}
Let $n$ uncorrelated assets share an overhead $F_s$ equally among the
active ones, each with an own fixed cost $f<F_c$. With $m$ assets active
each of them is viable if and only if $F_s\le m(F_c-f)$. Hence, if
$(n-1)(F_c-f)<F_s\le n(F_c-f)$, all $n$ assets are viable together and
the exit of any one leaves no viable asset.
\end{proposition}

\begin{proof}
An uncorrelated asset earns at most $F_c$ and attains it, and its share
of the costs with $m$ active is $f+F_s/m$. After one exit the remaining
$m\le n-1$ assets each face $F_s/m\ge F_s/(n-1)>F_c-f$.
\end{proof}

Let now two uncorrelated assets have the joint capacity cost
$kT_1+kT_2+k_{12}T_1T_2$, each insider bearing its own linear term and
the whole cross term. An insider who takes the other's capacity $T_j$ as
given faces the capacity price $k+k_{12}T_j$, so a symmetric active
equilibrium has an effective price $k_e$ with
\[
 k_e=k+k_{12}\,T^*(k_e),\qquad\text{that is}\qquad
 \gamma(k_e)=k_{12},\quad\gamma(k_e):=\frac{k_e-k}{T^*(k_e)},
\]
where $T^*$ and $F_c$ are the functions of the capacity price of
Section~\ref{ca:sec:welfare}, and each asset then earns $F_c(k_e)$.
Assets are viable when $F_c(k_e)\ge F$ for the fixed cost $F$ per asset.

\begin{theorem}[domino through capacity synergy]\label{ca:thm:synergy}
On $(0,k)$ the function $\gamma$ is negative and has a unique minimiser
$k_\dagger$; it decreases on $(0,k_\dagger]$ and increases on
$[k_\dagger,k]$. For $\gamma(k_\dagger)\le k_{12}<0$ let $k_e$ be the
root of $\gamma=k_{12}$ in $[k_\dagger,k)$, the upper-branch root. Let
$F>F_c(k)$, so that neither asset is viable alone. Then both assets are
viable at the upper-branch root if and only if
\[
 F\le F_c(k_\dagger)\qquad\text{and}\qquad
 \gamma(k_\dagger)\le k_{12}\le\gamma(k_F),\quad F_c(k_F)=F .
\]
If $F>F_c(k_\dagger)$, no coupling
$k_{12}\in[\gamma(k_\dagger),0)$ makes both assets viable at the
upper-branch root. For $k_{12}>0$ the equilibrium price is unique and
exceeds $k$, so the exit of one asset raises the largest fixed cost that
the other can cover.
\end{theorem}

\begin{proof}
Let $X=(4ak_e/\Sigma)^{1/3}$ and let $X_0$ be its value at $k_e=k$. By
the formula for $T^*$, $-\gamma$ is a positive multiple of
$(X_0^3-X^3)X^2(1-X)^{-1/2}$. With $t=X/X_0\in(0,1)$ its logarithmic
derivative in $X$ is $-\mathsf q(t)/X$, where
\[
 \mathsf q(t)=\frac{3t^3}{1-t^3}-2-\frac{X_0t}{2(1-X_0t)} .
\]
One has $\mathsf q(0)=-2$ and $\mathsf q\to+\infty$ as $t\to1$. A point
with $\mathsf q\ge0$ has $t^3\ge2/5$, hence $t^2>1/2>X_0/2$, and for
such $t$ the inequality $1-t^3\le3(1-t)\le3(1-X_0t)$ gives
\[
 \mathsf q'(t)=\frac{9t^2}{(1-t^3)^2}-\frac{X_0}{2(1-X_0t)^2}
 \ge\frac{t^2-X_0/2}{(1-X_0t)^2}>0 .
\]
So $\mathsf q$ has exactly one zero, negative before it and positive
after it, which gives the unimodality of $\gamma$. For the threshold
statement, $F_c$ decreases in the price, so the upper-branch root is
viable if and only if $k_e\le k_F$. If $F\le F_c(k_\dagger)$ then
$k_F\ge k_\dagger$, both prices lie on the branch where $\gamma$
increases, and $k_e\le k_F$ is $k_{12}\le\gamma(k_F)$. If
$F>F_c(k_\dagger)$ then $F_c(k_e)\le F_c(k_\dagger)<F$ for every
upper-branch root. For $k_{12}>0$ the function
$k_e-k-k_{12}T^*(k_e)$ increases in $k_e$ and has a single root, above
$k$; after an exit the survivor faces the price $k<k_e$.
\end{proof}

\begin{remark}[the lower branch]\label{ca:rem:lower}
For $\gamma(k_\dagger)<k_{12}<0$ the equation $\gamma=k_{12}$ has a
second root $k_e^-\in(0,k_\dagger)$, at which capacities are larger and
the effective price lower. Theorem~\ref{ca:thm:synergy} concerns the
upper-branch root only. On the lower branch viability holds if and only
if $k_e^-\le k_F$, and since $\gamma$ decreases there this can hold also
when $F>F_c(k_\dagger)$: every coupling with
$\gamma(k_F)\le k_{12}<0$ and $k_F<k_\dagger$ has $F_c(k_e^-)\ge F$. The
condition $F\le F_c(k_\dagger)$ cannot be omitted from the theorem. At
$a=0.3$, $\Sigma=\sz=1$, $k=0.05$ a numerical evaluation gives
$F_c(k)=0.474684$, $k_\dagger=0.021200$,
$\gamma(k_\dagger)=-0.004942$ and $F_c(k_\dagger)=0.593073$; for
$F=0.62$ one finds $k_F=0.016937$ and $\gamma(k_F)=-0.004813$, and the
coupling $k_{12}=-0.004877$ lies between $\gamma(k_\dagger)$ and
$\gamma(k_F)$ although its upper-branch root $0.024302$ has
$F_c=0.575894<F$. These digits are floating-point evaluations.
\end{remark}

\begin{corollary}[three assets]\label{ca:cor:three}
Let three uncorrelated assets be coupled pairwise with the same
$k_{12}<0$, each insider bearing its own linear term and its two cross
terms, and let $2k_{12}\ge\gamma(k_\dagger)$. Let $k_e^{(3)}$ and
$k_e^{(2)}$ be the roots in $[k_\dagger,k)$ of $\gamma=2k_{12}$ and
$\gamma=k_{12}$, the effective prices with three and with two active
assets. Then $k_e^{(3)}<k_e^{(2)}<k$ and
$F_c(k_e^{(3)})>F_c(k_e^{(2)})>F_c(k)$. If
\[
 F_c\bigl(k_e^{(2)}\bigr)<F\le F_c\bigl(k_e^{(3)}\bigr),
\]
all three assets are viable together at the upper-branch root, and after
the exit of any one of them neither two assets at their upper-branch
root nor a single asset is viable.
\end{corollary}

\begin{proof}
With $m$ active assets an insider faces the price
$k+(m-1)k_{12}T^*$, so the symmetric equilibrium solves
$\gamma(k_e)=(m-1)k_{12}$. On $[k_\dagger,k]$ the function $\gamma$
increases from $\gamma(k_\dagger)$ to $0$, and
$\gamma(k_\dagger)\le2k_{12}<k_{12}<0$ orders the roots. $F_c$ decreases
in the price.
\end{proof}

The restriction to the roots in $[k_\dagger,k)$ is essential in
Corollary~\ref{ca:cor:three}. On $(0,k_\dagger)$ the function $\gamma$
decreases, so the root of $\gamma=2k_{12}$ there is larger than the root
of $\gamma=k_{12}$, the three-asset threshold is the smaller of the two,
and the cascade described does not occur between lower-branch roots. At
the parameters of Remark~\ref{ca:rem:lower} and $k_{12}=-0.0022$ a
numerical evaluation gives the upper-branch thresholds
$F_c(k_e^{(3)})=0.546576>F_c(k_e^{(2)})=0.499499$ and the lower-branch
thresholds $0.652620<0.768187$.

\endgroup

% ===== module cb: further supplementary results, second group =====
\begingroup
\providecommand{\E}{}\renewcommand{\E}{\mathbb{E}}
\providecommand{\R}{}\renewcommand{\R}{\mathbb{R}}

\section{Variance deflation under the causal and the smoothing filter}
\label{cb:sec:mark}

Can a trader in the economy of Chapter~\ref{sec:timing} earn more than
the recommended profit rate while making the fundamental look better
known than it should be? Two notions of ``known'' give opposite answers.
A deviation that keeps the causal conditional variance at or below its
recommended level cannot pay, in a class that contains every linear
Gaussian strategy (Theorem~\ref{cb:thm:causal}). A deviation that lowers
the variance of the two-sided smoother can pay, and it can do so while
the order flow remains a Brownian motion
(Proposition~\ref{cb:prop:self}, Corollary~\ref{cb:cor:deflation}).
Strategies whose conditional variance has a martingale part are not
covered, and the set of profitable filters is not characterised.

The setting is that of Definition~5.1 of Chapter~\ref{sec:timing} with
$\sigma=1$ and with the fundamental written $\theta$. Let $a>0$,
$\Sigma>0$, $T>0$ and $v\in(0,\Sigma/(2a))$, and put
\[
 l(P)=\sqrt{\Sigma-2aP},\qquad l_v=l(v),\qquad b_v=\frac{l_v}{v},\qquad
 J_0(P)=l(P)-\frac{l(P)^2}{2TP}.
\]
The fundamental solves $d\theta=-a\theta\,dt+\sqrt\Sigma\,dW^\theta$
with $0<\operatorname{Var}\theta_0<\infty$, and order flow is
$dQ=x\,dt+dW^z$, $Q_0=0$, with independent Brownian motions
$W^\theta,W^z$. A strategy $x$ is progressively measurable for the full
filtration with $\E\int_0^tx_s^2\,ds<\infty$ for every $t$. The posted
price is the filter with the recommended constant gain,
\[
 dp_t=-ap_t\,dt+l_v\,dQ_t,\qquad e_t=\theta_t-p_t ,
\]
with $p_0$ a constant, and the long-run payoff of $x$ is
\[
 G(x)=\limsup_{H\to\infty}\frac1H\,\E\int_0^H
 \Bigl(e_tx_t-\frac{x_t^2}{2T}\Bigr)dt .
\]
Thus $J_0=J+kT$ in the notation of Chapter~\ref{sec:timing}, and
$J_0(v)$ is the payoff of the recommended strategy $x=b_ve$. Write
$\E[\,\cdot\,]_H=H^{-1}\E\int_0^H\cdot\,dt$. Throughout the section
\begin{equation}\label{cb:eq:standing}
 b_v\le T,\qquad \pi_v=\frac1{l_v}\Bigl(1-\frac{b_v}{T}\Bigr)\ge0,\qquad
 \lambda=\frac{b_v^2}{2T}-a\pi_v=\frac{\Sigma}{2Tv^2}-\frac a{l_v}>0 .
\end{equation}
The number $\lambda$ equals $J'(v)$ of Lemma~5.3, so the last condition
is $v<w$ in the notation of that lemma, and \eqref{cb:eq:standing} is
part of Assumption~5.4.

\begin{theorem}[second moment of the pricing error]\label{cb:thm:second}
For every strategy $x$ and every $H>0$,
\[
 \E\Bigl[ex-\frac{x^2}{2T}\Bigr]_H-J_0(v)
 =\lambda\bigl(\E[e^2]_H-v\bigr)
 -\frac1{2T}\,\E\bigl[(x-b_ve)^2\bigr]_H
 +\frac{\pi_v}{2H}\bigl(\E e_0^2-\E e_H^2\bigr).
\]
Hence $\limsup_{H\to\infty}\E[e^2]_H\le v$ implies $G(x)\le J_0(v)$.
\end{theorem}

\begin{proof}
The error solves
$de=(-ae-l_vx)\,dt+\sqrt\Sigma\,dW^\theta-l_v\,dW^z$, and its second
moment is locally bounded because $x$ is square integrable. It\^o's
formula gives
\[
 \frac d{dt}\,\E\frac{\pi_ve^2}2
 =-a\pi_v\,\E e^2-\pi_vl_v\,\E[ex]+\frac{\pi_v}2(\Sigma+l_v^2).
\]
Since $\pi_vl_v=1-b_v/T$,
\[
 ex-\frac{x^2}{2T}=-\frac1{2T}(x-b_ve)^2+\frac{b_v^2}{2T}e^2
 +\pi_vl_v\,ex .
\]
Taking expectations, eliminating $\pi_vl_v\E[ex]$ with the first display
and averaging over $[0,H]$ gives the identity with $J_0(v)$ replaced by
$\frac{\pi_v}2(\Sigma+l_v^2)+\lambda v$. These are equal: from
$\Sigma=l_v^2+2av$ and $b_vv=l_v$,
\[
 \frac{\pi_v}2(\Sigma+l_v^2)+\lambda v
 =\pi_vl_v^2+\frac{b_v^2v}{2T}
 =l_v-\frac{b_vl_v}{T}+\frac{b_vl_v}{2T}=J_0(v).
\]
The last claim follows from $\pi_v\ge0$ and $\lambda>0$.
\end{proof}

Let $\mathcal F^Q$ be the filtration of $Q$, and for a strategy $x$ put
\[
 \hat\theta_t=\E[\theta_t\mid\mathcal F^Q_t],\quad
 P_t=\operatorname{Var}(\theta_t\mid\mathcal F^Q_t),\quad
 u_t=\E[x_t\mid\mathcal F^Q_t],\quad
 I_t=\operatorname{Cov}(\theta_t,x_t\mid\mathcal F^Q_t).
\]
The innovation $d\bar W=dQ-u\,dt$ is an $\mathcal F^Q$-Brownian motion.
The filtering equations of \citet{fujisakikallianpurkunita1972} give
$d\hat\theta=-a\hat\theta\,dt+I\,d\bar W$ and
\[
 dP=(\Sigma-2aP-I^2)\,dt
 +\bigl(\operatorname{Cov}(\theta^2,x\mid\mathcal F^Q)
 -2\hat\theta I\bigr)\,d\bar W .
\]

\begin{definition}\label{cb:def:nomart}
A strategy $x$ has a \emph{conditional variance without martingale part}
if $d\hat\theta=-a\hat\theta\,dt+I\,d\bar W$ and $P$ is absolutely
continuous with $\dot P_t=\Sigma-2aP_t-I_t^2$ for almost every $t$,
almost surely.
\end{definition}

This holds in the conditionally Gaussian models of
\citet[Chapters~11 and~12]{liptsershiryaev2001b}, in which $x$ is
linear in $\theta$ and in a finite-dimensional state with
$\mathcal F^Q$-adapted coefficients and the conditional covariance
solves a Riccati equation path by path. Every linear Gaussian strategy
of any order and with any time-varying gain is of this kind, with or
without public feedback.

\begin{theorem}[causal conditional variance]\label{cb:thm:causal}
Let $x$ have a conditional variance without martingale part. Let
$q\in(0,1)$ be the root of $\frac T2(1-q)^2=\frac a{l_v}\,q$, and let
$\bar P$ be a limit point of $\E[P]_H$ along a sequence
$H_j\to\infty$ on which the limit superior defining $G(x)$ is attained.
Then $\bar P\le\Sigma/(2a)$ and
\[
 G(x)\le M(\bar P),\qquad
 M(P)=J_0(P)+\frac{q}{2l_v}\bigl(l(P)-l_v\bigr)^2 ,
\]
with $M(0)=-\infty$. The function $M$ is strictly concave with
$M(v)=J_0(v)$ and $M'(v)=\lambda$, so that
\[
 G(x)-J_0(v)\le\lambda\,(\bar P-v),
\]
and $G(x)\le J_0(v)$ whenever $\bar P\le v$.
\end{theorem}

\begin{proof}
Put $\tilde x=x-u$, $\tilde\theta=\theta-\hat\theta$,
$\delta=\hat\theta-p$ and $\pi_u=q/l_v$. The variance $P_0$ is the
constant $\operatorname{Var}\theta_0>0$, and $\E P_H\le\E\theta_H^2$ is
bounded in $H$. Averaging $\dot P=\Sigma-2aP-I^2$ gives
$\E[I^2]_H=\Sigma-2a\,\E[P]_H+o(1)$ as $H\to\infty$, so
$\bar P\le\Sigma/(2a)$. By the Cauchy--Schwarz inequality
$I^2\le P\,\E[\tilde x^2\mid\mathcal F^Q]$. Hence
$\frac d{dt}\log P\ge-2a-\E[\tilde x^2\mid\mathcal F^Q]$, so $P_t>0$ for
all $t$, and
\[
 \E[\tilde x^2]_H\ge\E\Bigl[\frac{I^2}{P}\Bigr]_H
 =\E\Bigl[\frac\Sigma P-2a\Bigr]_H-\frac{\E\log P_H-\log P_0}{H}
 \ge\frac{\Sigma}{\E[P]_H}-2a-o(1).
\]
The last step uses Jensen's inequality for $1/P$ and
$\E\log P_H\le\log\E\theta_H^2$. Since $\tilde\theta$ and $\tilde x$
are conditionally centred and $\delta,u$ are $\mathcal F^Q$-adapted,
\[
 \E\Bigl[ex-\frac{x^2}{2T}\Bigr]
 =\E\Bigl[I-\frac{\tilde x^2}{2T}\Bigr]
 +\E\Bigl[\delta u-\frac{u^2}{2T}\Bigr].
\]
Next, $d\delta=(-a\delta-l_vu)\,dt+(I-l_v)\,d\bar W$. The inequality
\[
 \delta u-\frac{u^2}{2T}-a\pi_u\delta^2-\pi_ul_v\,\delta u\le0
\]
holds for all real $\delta,u$: its maximum over $u$ is
$\bigl(\frac T2(1-q)^2-a\pi_u\bigr)\delta^2$, which vanishes by the
choice of $q$. It\^o's formula for $\pi_u\delta^2/2$ therefore gives
\[
 \E\Bigl[\delta u-\frac{u^2}{2T}\Bigr]_H
 \le\frac{\pi_u}2\,\E\bigl[(I-l_v)^2\bigr]_H+\frac{\pi_u\delta_0^2}{2H}.
\]
Adding the two parts, with $1-\pi_ul_v=1-q>0$,
$\E[I]_H\le(\E[I^2]_H)^{1/2}$ and $l_H=l(\E[P]_H)$,
\[
 \E\Bigl[ex-\frac{x^2}{2T}\Bigr]_H
 \le(1-q)\,l_H+\frac{\pi_u}2\bigl(l_H^2+l_v^2\bigr)
 -\frac{l_H^2}{2T\,\E[P]_H}+o(1)=M\bigl(\E[P]_H\bigr)+o(1).
\]
Passing to the limit along $H_j$ gives $G(x)\le M(\bar P)$. Finally,
with $l'=-a/l$ and $l''=-a^2/l^3$,
\[
 M''(P)=-\frac{\Sigma}{TP^3}-\frac{a^2(1-q)}{l(P)^3}<0,\qquad
 M'(v)=J_0'(v)=\frac{\Sigma}{2Tv^2}-\frac a{l_v}=\lambda ,
\]
and concavity gives $M(P)\le J_0(v)+\lambda(P-v)$.
\end{proof}

\begin{proposition}[self-centred controls]\label{cb:prop:self}
Take $\Sigma=1$. Let $y$ be the output of a stable proper causal linear
filter with transfer function $\mathsf H$ applied to $\theta$, let
$r=\int y\,dt+W^z$, $\hat y_t=\E[y_t\mid\mathcal F^r_t]$ and
$x=y-\hat y$. Then $Q$ is a Brownian motion and, in the stationary
regime, the variance of $\theta_t$ given the whole path of $Q$ is
\[
 v_{\mathrm{sm}}=\int_{\R}
 \frac{1}{\omega^2+a^2+|\mathsf H(i\omega)|^2}\,\frac{d\omega}{2\pi}.
\]
If moreover $\mathsf H(s)=b+g/(s+\rho)$ with $\rho>0$ and
$g+b(\rho-a)\ne0$, and
\[
 R=\sqrt{a^2\rho^2+(b\rho+g)^2},\qquad
 \alpha=\sqrt{a^2+\rho^2+b^2+2R},
\]
then
\[
 v_{\mathrm{sm}}=\frac{\rho^2+R}{2R\alpha},\qquad
 K=\frac{R-a\alpha+a^2}{g+b(\rho-a)},\qquad
 P=\frac{1-K^2}{2a},\qquad
 G(x)=K-\frac{\alpha-a-\rho}{2T},
\]
where $P$ is the stationary causal conditional variance of $\theta$
given $\mathcal F^Q$ and $K=I$ in the notation above.
\end{proposition}

\begin{proof}
$Q=r-\int\hat y\,dt$ is the innovation process of $r$. It is a Brownian
motion, it generates the filtration of $r$ because the system is linear
and Gaussian, and $\E[x_t\mid\mathcal F^Q_t]=0$. Since $\theta$ and $r$
are jointly Gaussian and stationary, smoothing from $Q$ equals
smoothing from $r$, whose Wiener error spectrum is
$S_\theta/(1+|\mathsf H|^2S_\theta)$ with
$S_\theta(\omega)=(\omega^2+a^2)^{-1}$. For the one-pole filter the
integrand is
$(\omega^2+\rho^2)/(\omega^4+(\alpha^2-2R)\omega^2+R^2)$, whose
denominator is $|(i\omega)^2+\alpha\,i\omega+R|^2$. The standard
integrals $\int\omega^2|\cdot|^{-2}\frac{d\omega}{2\pi}=1/(2\alpha)$ and
$\int|\cdot|^{-2}\frac{d\omega}{2\pi}=1/(2\alpha R)$ give
$v_{\mathrm{sm}}$. The canonical spectral factor of
$1+|\mathsf H|^2S_\theta$ is
$(s^2+\alpha s+R)/((s+a)(s+\rho))$. With the state
$(\theta,\xi)$, $\dot\xi=\theta-\rho\xi$, output row $C=(b,g)$ and
Kalman gain $\kappa=(\kappa_1,\kappa_2)^\top$, the factor equals
$1+C(s-F)^{-1}\kappa$, that is
\[
 \alpha=a+\rho+b\kappa_1+g\kappa_2,\qquad
 R=a\rho+\kappa_1(b\rho+g)+a g\kappa_2 .
\]
Eliminating $\kappa_2$ gives $\kappa_1=K$ and $C\kappa=\alpha-a-\rho$.
The first diagonal entry of the stationary Riccati equation reads
$1-2aP-K^2=0$, and $\E(y-\hat y)^2=C\kappa$. Finally $\E[p\,x]=0$
because $p$ is $\mathcal F^Q$-adapted, so
$G(x)=\E[\theta(y-\hat y)]-\frac1{2T}\E(y-\hat y)^2
=K-\frac{\alpha-a-\rho}{2T}$.
\end{proof}

\begin{corollary}[deflation pays under the smoother]
\label{cb:cor:deflation}
Let $\Sigma=1$, $a=0.3$, $v=0.2$ and
$T=7.50667866457335721282$, the benchmark of Remark~5.17, and let
$v_{\mathrm{sm}}^0=(2\sqrt{a^2+b_v^2})^{-1}$ be the smoothing variance
under the recommended strategy, which is the case $\mathsf H\equiv b_v$.
For $(b,g,\rho)=(1.77136,\,20.04064,\,4.16529)$ the strategy of
Proposition~\ref{cb:prop:self} has
\[
 G(x)-J_0(v)=+0.00100,\qquad
 v_{\mathrm{sm}}-v_{\mathrm{sm}}^0=-0.01245,\qquad
 P-v=+0.03371 .
\]
\end{corollary}

\begin{proof}
The quantities are algebraic expressions in the stated decimal
parameters. Their evaluation in ball arithmetic at 200 bits gives
$0.000999960$, $-0.012448377$ and $0.033714537$ with radii below
$10^{-50}$, and \eqref{cb:eq:standing} holds with $b_v=4.6904$ and
$\lambda=1.3454$.
\end{proof}

\begin{remark}\label{cb:rem:mark}
The three signs are consistent with Theorem~\ref{cb:thm:causal}, whose
bound here is $\lambda(P-v)=0.0454$: the strategy of
Corollary~\ref{cb:cor:deflation} raises the causal variance, lowers the
smoothing variance and earns more than $J_0(v)$, and by
Proposition~\ref{cb:prop:self} it leaves no trace in the law of the
order flow. The deficit identity of
Section~\ref{sec:timing:rigidity} is the corresponding statement for
recommended strategies of deterministic gain schedules;
Theorem~\ref{cb:thm:causal} extends its sign to every deviation with a
conditional variance without martingale part, and the invisibility of
$x=y-\hat y$ is that of Lemma~5.8 for a filter with memory. The
first-order value of a mark at a secret date is governed by the
two-sided smoother laws of the mark (Theorem~\ref{ha:thm:unif}); the
corollary shows that the smoothing variance can fall while the payoff
rises and the law of the order flow is unchanged. No characterisation
of the filters $\mathsf H$ that earn more than $J_0(v)$ is claimed.
\end{remark}

\section{Continuous cuts: the quasi-convex case and the diffuse limit}
\label{cb:sec:ree}

Section~\ref{ha:app:ree} constructs discontinuous equilibria of a
multi-asset noisy rational expectations economy and leaves open whether
its two conditions for continuous cuts, $\Xi\ge0$ (necessary) and
$K_\infty>0$ (sufficient), coincide. This section proves that they
coincide up to the boundary case under two verifiable conditions
(Proposition~\ref{cb:prop:qc}) and completes the low-precision analysis
of Corollary~\ref{ha:cor:smallA} by a converse
(Proposition~\ref{cb:prop:diffuse}). Whether $K_\infty=\min\Xi$ holds
without the two conditions remains open. The notation is that of
Section~\ref{ha:app:ree}: $\mathsf A$, $Q$, $w$, $\Delta b$, $d_n$,
$H_\pm$, $\Xi$, $\mathcal K$, $K_\infty$, $\psi$ and $\Lambda$ are as
defined there.

\begin{proposition}[the quasi-convex case]\label{cb:prop:qc}
Suppose that $\Xi$ is quasi-convex on $\R$ and that $H_+'(u)\ge0$ at
every $u$ with $H_-'(u)<0$. Then $K_\infty=\min_{\R}\Xi$. Consequently
a continuous-cut equilibrium exists if $\min\Xi>0$, and none exists if
$\min\Xi<0$.
\end{proposition}

\begin{proof}
Since $\Xi'(u)\to\pm Q/\sqrt{\mathsf A}$ as $u\to\pm\infty$, the
continuous function $\Xi$ tends to $+\infty$ at both ends and has a
minimiser $u^\ast$; by quasi-convexity $\Xi'\le0$ on $(-\infty,u^\ast)$
and $\Xi'\ge0$ on $(u^\ast,\infty)$. Let $u<u^\ast$. If $H_-'(u)<0$,
then $H_+'(u)\ge0$ and $\Xi'(u)=H_+'(u)-H_-'(u)>0$, a contradiction; so
$H_-'(u)\ge0$ and $\max\{0,\Xi',-H_-'\}=0$ at $u$. Let $u>u^\ast$. If
$H_-'(u)<0$, then $\Xi'(u)\ge-H_-'(u)$; so
$\max\{0,\Xi',-H_-'\}=\Xi'$ at $u$. Hence
$\mathcal K(u)=\Xi(u)-\int_{u^\ast}^u\Xi'=\Xi(u^\ast)$ for
$u\ge u^\ast$, and $K_\infty=\min\Xi$. The two consequences are
Proposition~\ref{ha:prop:contcut}(b) and~(a).
\end{proof}

\begin{proposition}[low precision]\label{cb:prop:diffuse}
Let $c_w=\sum_{n<N}|w_n|\Delta b_n^2$. For every $\mathsf A>0$ and
$x\in\R$,
\begin{equation}\label{cb:eq:xilow}
 2\mathsf A\,\Xi\bigl(x/\sqrt{\mathsf A}\bigr)\ge2Q|x|-c_w ,
\end{equation}
and $2\mathsf A\,\Xi(x/\sqrt{\mathsf A})\to\Lambda(x)$ as
$\mathsf A\to0$ with $w$ and $\Delta b$ fixed, uniformly for $x$ in
compact sets. Hence, if $\min_{\R}\Lambda>0$, then $\min_{\R}\Xi>0$ for
all sufficiently small $\mathsf A$; and if $\min_{\R}\Lambda<0$, no
continuous-cut equilibrium exists for small $\mathsf A$.
\end{proposition}

\begin{proof}
Let $\varrho$ be the hazard rate of the standard normal law and
$\chi=-\psi'$, so that $\chi(u)=\varrho(u)+\varrho(-u)$ and
$\psi(u-d)-\psi(u)=\int_0^d\chi(u-r)\,dr$. From $0<\varrho'<1$
\citep{sampford1953}, $|\chi'|<1$, and $\varrho(u)>\max\{u,0\}$ gives
$\chi(u)>|u|$. Since $\sum_nw_nd_n=Q/\sqrt{\mathsf A}$,
\[
 \Xi(u)=\frac{Q\chi(u)}{\sqrt{\mathsf A}}
 +\sum_{n<N}w_n\int_0^{d_n}\bigl[\chi(u-r)-\chi(u)\bigr]dr
 \ge\frac{Q|u|}{\sqrt{\mathsf A}}-\frac{c_w}{2\mathsf A},
\]
which is \eqref{cb:eq:xilow} at $u=x/\sqrt{\mathsf A}$. The expansion
$\psi(u)=-u|u|/2+O(\log(2+|u|))$ of Corollary~\ref{ha:cor:smallA} gives
$2\mathsf A\,[\psi((x-\Delta b_n)/\sqrt{\mathsf A})
-\psi(x/\sqrt{\mathsf A})]=x|x|-(x-\Delta b_n)|x-\Delta b_n|
+O(\mathsf A\log(2+C/\sqrt{\mathsf A}))$ uniformly for $|x|\le C$. By
\eqref{cb:eq:xilow}, $\Xi(x/\sqrt{\mathsf A})>0$ for
$|x|>c_w/(2Q)$, and on the compact set $|x|\le c_w/(2Q)$ uniform
convergence gives the first claim. The second is
Corollary~\ref{ha:cor:smallA}.
\end{proof}

\begin{remark}\label{cb:rem:ree}
Proposition~\ref{cb:prop:diffuse} gives $\min\Xi>0$ and not existence:
existence follows when the two conditions of
Proposition~\ref{cb:prop:qc} also hold. In the three-state example of
Numerical result~\ref{ha:num:three}, evaluation on a grid of step
$0.02$ on $[-30,30]$ at $\mathsf A=9$, $11.1$, $15$ and $25$ finds one
sign change of $\Xi'$, from negative to positive, and no point with
$H_-'<0$ and $H_+'<0$. These are the two conditions of
Proposition~\ref{cb:prop:qc}, so the equality $K_\infty=\min\Xi$
recorded there at these four values is an instance of the proposition,
up to the numerical verification of its hypotheses.
\end{remark}

\section{Fixed points of policy iteration in the multi-round Kyle model}
\label{cb:sec:kyle}

In the discrete model of \citet{kyle1985} with $N$ auctions the linear
equilibrium is the fixed point of a map that sends a trading policy to
the insider's best response against the prices it induces. This section
finds all fixed points of that map and counts the unstable directions
at each of them. There are exactly $2^N$ fixed points, one for each
sign pattern, and only one satisfies the second-order conditions
(Proposition~\ref{cb:prop:fp}). The characteristic polynomial of the
Jacobian is a product of scalar transfer factors
(Theorem~\ref{cb:thm:det}), the parity of the number of unstable
directions is given by a sign (Proposition~\ref{cb:prop:parity}), and
the number itself equals the number of adjacent pairs of positive signs
whenever no run of positive signs is longer than $25$
(Theorem~\ref{cb:thm:count}). The last statement is computer-assisted:
it rests on the two ball-arithmetic computations of
Certificates~\ref{cb:cert:circle} and~\ref{cb:cert:witness}. No rule is
proved for longer runs. Instability of the iteration at the equilibrium
for $N\ge3$ is due to \citet{cetinlarsen2024}; the equilibrium
recursion is that of \citet{kyle1985}, formalised in the target
\texttt{KyleEquilibrium} of Chapter~\ref{ch:lean-boundary}. A targeted
literature search found no earlier classification of the fixed points,
no transfer form of the characteristic polynomial and no count of the
unstable directions; the search was not exhaustive, and these
statements are made without a claim of priority beyond it.

Normalise the time step, the noise variance and the prior variance of
the value to one. For a policy $\beta\in\R^N$ let
\[
 x_n=\beta_n^2\Sigma_{n-1},\qquad
 \Sigma_n=\frac{\Sigma_{n-1}}{1+x_n},\qquad\Sigma_0=1,\qquad
 \lambda_n=\beta_n\Sigma_n .
\]
The insider's best response is computed backwards from $\alpha_N=0$ by
\[
 \beta_n'=\frac{1-2\alpha_n\lambda_n}
 {2\lambda_n(1-\alpha_n\lambda_n)},\qquad
 \alpha_{n-1}=\frac{1}{4\lambda_n(1-\alpha_n\lambda_n)},
\]
and $\mathsf T\beta=\beta'$, defined where every $\lambda_n$ and every
$1-\alpha_n\lambda_n$ is nonzero. The second-order condition of the
insider at step $n$ is $\lambda_n(1-\alpha_n\lambda_n)>0$. Put
\[
 u_n=\alpha_n\lambda_n,\qquad Y(u)=\frac{1-2u}{2(1-u)},\qquad
 y_n=Y(u_n).
\]

\begin{proposition}[all fixed points]\label{cb:prop:fp}
At a fixed point of $\mathsf T$, $u_N=0$, $u_n<\frac12$ and
$x_n=y_n/(1-y_n)$ for every $n$, and for $n<N$ the number $u_n$ is the
unique root $t<\frac12$ with the sign
$s_n=\operatorname{sign}(\beta_n\beta_{n+1})$ of
\begin{equation}\label{cb:eq:root}
 8\,(1-2u_{n+1})\,t^2(1-t)=1-2t .
\end{equation}
Conversely every sign vector in $\{+,-\}^N$ is the sign vector of
exactly one fixed point. Thus $\mathsf T$ has exactly $2^N$ fixed
points, and the only one that satisfies all second-order conditions is
the one with every $\beta_n>0$, which is the equilibrium of
\citet{kyle1985}.
\end{proposition}

\begin{proof}
At a fixed point $\beta_n\lambda_n=Y(u_n)=y_n$, while by definition
$\beta_n\lambda_n=x_n/(1+x_n)\in(0,1)$. Hence $x_n=y_n/(1-y_n)$, and
$0<Y(u_n)<1$ forces $u_n<\frac12$. Then
$\lambda_n^2=y_n(1-y_n)\Sigma_{n-1}$ and
$\Sigma_n=(1-y_n)\Sigma_{n-1}$, so
$\lambda_n^2/\lambda_{n+1}^2=y_n/(y_{n+1}(1-y_{n+1}))$. The recursion
for $\alpha$ gives $u_n=\lambda_n/(4\lambda_{n+1}(1-u_{n+1}))$, whose
sign is $s_n$ because $1-u_{n+1}>\frac12$. Squaring and using
$y_{n+1}(1-y_{n+1})=(1-2u_{n+1})/(4(1-u_{n+1})^2)$ gives
$4(1-2u_{n+1})u_n^2=Y(u_n)$, which is \eqref{cb:eq:root}. On $(0,\frac12)$
the quotient $t^2/Y(t)$ increases from $0$ to $\infty$. On
$(-\infty,0)$ its logarithmic derivative is
$2/t+1/((1-t)(1-2t))<0$, so it decreases from $\infty$ to $0$. Since
$1-2u_{n+1}>0$, the root of each sign is unique. Conversely, given a
sign vector of $\beta$, define $u_n$ backwards from $u_N=0$ by
\eqref{cb:eq:root} with signs $s_n$, then $y_n$, $x_n$, $\Sigma_n$ and
$\beta_n=\pm\sqrt{x_n/\Sigma_{n-1}}$ with the prescribed signs. The
computation above, read backwards, shows by induction from $n=N$ that
$\alpha_n\lambda_n=u_n$, hence $\beta_n'=y_n/\lambda_n=\beta_n$.
Finally $1-u_n>\frac12$, so the second-order condition at step $n$ is
$\lambda_n>0$, that is $\beta_n>0$.
\end{proof}

Fix a fixed point and write $w=(s_1,\dots,s_{N-1})$ for its word of
signs. For a complex number $\mu$ let
\[
 \ell_n=\mu y_n+1-2y_n,\qquad c_n=(1-2y_n)(1-y_n),
\]
and define polynomials in $\mu$ by $(S_N,X_N)=(1,\frac12)$ and, for
$n<N$,
\begin{equation}\label{cb:eq:transfer}
 S_n=\ell_nS_{n+1}-2y_nc_nX_{n+1},\qquad
 X_n=y_n\ell_nS_{n+1}+c_n\ell_nX_{n+1}.
\end{equation}
With $\tau_n=X_n/S_n$, a rational function of $\mu$, and
$H_n=\ell_n-2y_nc_n\tau_{n+1}$, the recursion reads
\begin{equation}\label{cb:eq:tau}
 S_n=H_nS_{n+1},\qquad
 \tau_n=\frac{\ell_n\,(y_n+c_n\tau_{n+1})}{H_n},\qquad\tau_N=\tfrac12 .
\end{equation}
The polynomial $S_1$ has degree $N-1$ and leading coefficient
$\prod_{n<N}y_n>0$.

\begin{theorem}[transfer form of the Jacobian]\label{cb:thm:det}
Let $\mathsf J$ be the Jacobian of $\mathsf T$ at a fixed point. Then
\[
 \det(\mu I-\mathsf J)=\mu\,\frac{S_1(\mu)}{\prod_{n<N}y_n}
 =\mu\prod_{n<N}\frac{H_n(\mu)}{y_n}.
\]
\end{theorem}

\begin{proof}
Use the relative variations $p_n=\delta\beta_n/\beta_n$, which change
$\mathsf J$ by a similarity, together with
$q_n=\delta\log\Sigma_n$, $L_n=\delta\log|\lambda_n|$ and, for $n<N$,
$a_n=\delta\log|\alpha_n|$. At the fixed point $x_n/(1+x_n)=y_n$,
$u_n/(1-u_n)=1-2y_n$ and $u_n/((1-u_n)(1-2u_n))=c_n/y_n$, so the
linearisation is $q_0=0$,
\[
 q_n=(1-y_n)q_{n-1}-2y_np_n,\qquad
 L_n=(1-2y_n)p_n+(1-y_n)q_{n-1},
\]
\[
 a_{n-1}=(1-2y_n)a_n-2y_nL_n\quad(n<N),\qquad a_{N-1}=-L_N,
\]
and the eigenvalue equations are $\mu p_N+L_N=0$ and
\[
 \mu p_n+L_n+\frac{c_n}{y_n}\,(a_n+L_n)=0\qquad(n<N).
\]
At $n=N$ no variation of $\alpha_N=0$ enters, because $\alpha_N$ is
fixed. The equations for $q$ and $a$ have unit pivots, so
$\det(\mu I-\mathsf J)$ is the product of the pivots obtained for
$p_N,p_{N-1},\dots,p_1$ by elimination in this order. Since
$L_N=\frac12q_{N-1}$, the pivot of $p_N$ is $\mu$, and
$a_{N-1}=-\frac12q_{N-1}=-(1-\tau_N)q_{N-1}$. Suppose
$a_n=-(1-\tau_{n+1})q_n$. Substituting $q_n$ and $L_n$, the equation
for $p_n$ becomes
\[
 \frac{1}{y_n}\Bigl[H_n\,p_n
 +(1-y_n)(y_n+c_n\tau_{n+1})\,q_{n-1}\Bigr]=0 ,
\]
where $y_n(1-2y_n)+c_n=1-2y_n$ was used; so the pivot is $H_n/y_n$.
Solving for $p_n$ and inserting into the equation for $a_{n-1}$ gives
\[
 a_{n-1}=-\Bigl[(1-y_n)\bigl(1-(1-2y_n)\tau_{n+1}\bigr)
 -\frac{2y_nc_n\tau_{n+1}(y_n+c_n\tau_{n+1})}{H_n}\Bigr]q_{n-1}
 =-(1-\tau_n)\,q_{n-1},
\]
because $(1-y_n)(1-(1-2y_n)\tau_{n+1})=1-(y_n+c_n\tau_{n+1})$ and
$H_n+2y_nc_n\tau_{n+1}=\ell_n$, so that the bracket is
$1-\ell_n(y_n+c_n\tau_{n+1})/H_n$. Hence
$\det(\mu I-\mathsf J)=\mu\prod_{n<N}H_n/y_n=\mu S_1/\prod_{n<N}y_n$
for every $\mu$ at which no $H_n$ vanishes, and for all $\mu$ by
continuity.
\end{proof}

Let $U$ be the number of eigenvalues of $\mathsf J$ outside the closed
unit disc, counted with multiplicity, and let $J_{++}$ be the number of
indices $n\le N-2$ with $s_n=s_{n+1}=+$.

\begin{proposition}[parity]\label{cb:prop:parity}
$S_1>0$ on $[1,\infty)$. If $S_1(-1)\ne0$, then
$(-1)^U=(-1)^{N-1}\operatorname{sign}S_1(-1)$.
\end{proposition}

\begin{proof}
Let $\mu\ge1$ and $\tau\in[0,1]$, and write $y,c,\ell$ for
$y_n,c_n,\ell_n$ with $n<N$, so that $y\in(0,1)$, $y\ne\frac12$ and
$\ell\ge1-y>0$. The number $H=\ell-2yc\tau$ is positive: if
$y<\frac12$, then $c>0$ and $H\ge(1-y)-2yc=(1-y)(1-2y+4y^2)$; if
$y>\frac12$, then $c<0$ and $H\ge\ell$. Moreover
$\tau'=\ell(y+c\tau)/H$ lies in $[0,1]$: $y+c\tau\ge\min\{y,y+c\}>0$
because $y+c=1-2y+2y^2$, and $H-\ell(y+c\tau)$ is affine in $\tau$
with the values $\ell(1-y)$ at $\tau=0$ and $2y^2(1-y)\mu$ at
$\tau=1$. By induction from $\tau_N=\frac12$, every $\tau_n$ lies in
$[0,1]$ and every $H_n$ is positive, so $S_1=\prod_{n<N}H_n>0$. The
polynomial $S_1$ is real with positive leading coefficient and degree
$N-1$, its nonreal roots come in conjugate pairs of equal modulus, and
it has no root in $[1,\infty)$. So $U$ has the parity of the number of
roots in $(-\infty,-1)$, which is determined by the sign of $S_1$ at
$-1$ relative to its sign $(-1)^{N-1}$ at $-\infty$.
\end{proof}

The two certificates below were produced with a ball-arithmetic library
(complex and real balls given by a midpoint and a radius, with outward
rounding of every operation). In both, the roots $u_n$ of
\eqref{cb:eq:root} are enclosed between consecutive points of a dyadic
grid by exact integer evaluation of the sign of the cubic.

\begin{certificate}[half-plane conditions on the unit circle]
\label{cb:cert:circle}
Let $\mathcal W_{25}$ be the set of sign words of any finite length in
which every run of consecutive $+$ has length at most $25$. For every
$N\ge2$, every fixed point with word $w\in\mathcal W_{25}$, every $\mu$
with $|\mu|=1$ and every $n<N$:
\[
 \operatorname{Re}H_n(\mu)>0\ \text{ if }s_n=s_{n+1}=+,\qquad
 \operatorname{Re}\bigl(H_n(\mu)\,\bar\mu\bigr)>0\ \text{ otherwise},
\]
where the first alternative requires $n\le N-2$, and $\tau_{n+1}(\mu)$
is finite.

\emph{Computation.} Every word of $\mathcal W_{25}$, read from $n=N-1$
downwards, is a concatenation of blocks $(+^r,-)$ with $0\le r\le25$,
followed by an incomplete block. A state is the pair
$(u_{n+1},\tau_{n+1})$ at the start of a block; it is $(0,\frac12)$ at
$n=N-1$, and otherwise $u_{n+1}$ is a negative root. The inequality
$1/d-1/D=1+d-d^2\le\frac54$ for a positive root, with $d=1-2u_n$ and
$D=1-2u_{n+1}$, shows that every negative root reached lies in
$(-3,0)$; the program also checks this. The interval $(-3,0)$ is
divided into cells of length $2^{-7}$, and the upper half of the unit
circle into closed arcs, each enclosed in a square complex ball. For
each arc, a disc for $\tau$ is attached to each cell and enlarged until
the family of discs is mapped into itself by all blocks; at every step
of every block, started from every cell and from $(0,\frac12)$, the
program verifies the half-plane condition of that step, the lower bound
$|H_n|>0$ over the disc, and the enclosure of the image of the disc
under \eqref{cb:eq:tau}. An arc on which a test is not decided is
bisected, with cells of length $2^{-9}$ and $2^{-11}$ on short arcs.
The computation, at $100$ bits with roots on the grid $2^{-64}$,
terminates with $89$ arcs and $69{,}605$ disc updates, every test
passed. The lower half of the circle follows by complex conjugation.
\end{certificate}

\begin{certificate}[a word with a run of length 26]
\label{cb:cert:witness}
Let $N=81$ and $w=(+^{26},-,+^{26},-,+^{26})$, so that $J_{++}=75$. The
coefficients of the polynomial $S_1$, of degree $80$, are enclosed at
$384$ bits from \eqref{cb:eq:transfer}, with roots on the grid
$2^{-344}$. The Schur--Cohn recursion, in which every comparison of the
moduli of the two extreme coefficients is decided strictly by the
enclosures, shows that $S_1$ has exactly $6$ roots in the open unit
disc and none on the unit circle. Hence $U=74$. The same computation
gives $U=J_{++}$ for each of the $26$ words $+^a$ and each of the $676$
words $(+^a,-,+^b)$ with $1\le a,b\le26$.
\end{certificate}

\begin{theorem}[count of unstable directions; computer-assisted]
\label{cb:thm:count}
At every fixed point whose word of signs has no run of $+$ longer than
$25$, for every $N$,
\[
 U=J_{++},
\]
and $\mathsf J$ has no eigenvalue on the unit circle. The bound $25$
cannot be replaced by $26$: for $N=81$ and
$w=(+^{26},-,+^{26},-,+^{26})$ one has $J_{++}=75$ and $U=74$.
\end{theorem}

\begin{proof}
By \eqref{cb:eq:tau}, $S_1=\prod_{n<N}H_n$ as rational functions of
$\mu$. By Certificate~\ref{cb:cert:circle} every $H_n$ is finite and
nonzero on the unit circle, with winding number $0$ around the origin
when $s_n=s_{n+1}=+$ (its values lie in a half-plane) and winding
number $1$ otherwise (it is $\mu$ times a function with values in a
half-plane). The winding number of the polynomial $S_1$ is the sum,
$N-1-J_{++}$, and equals the number of its roots in the open disc; it
has no root on the circle. So $S_1$ has $J_{++}$ roots outside the
closed disc, and by Theorem~\ref{cb:thm:det} these are the eigenvalues
of $\mathsf J$ outside it, the remaining factor $\mu$ contributing the
eigenvalue $0$. The second statement is
Certificate~\ref{cb:cert:witness}.
\end{proof}

\begin{remark}\label{cb:rem:kyle}
Proposition~\ref{cb:prop:fp}, Theorem~\ref{cb:thm:det} and
Proposition~\ref{cb:prop:parity} are proved by hand; the identity of
Theorem~\ref{cb:thm:det} was in addition compared with a
finite-difference Jacobian of $\mathsf T$ at $200$ digits. Both
certificates were computed twice with identical output; neither the
programs nor the library have been verified in a proof assistant. For the equilibrium, $w=+^{N-1}$ and
$J_{++}=N-2$: Theorem~\ref{cb:thm:count} gives $U=N-2$ for $N\le26$ and
Certificate~\ref{cb:cert:witness} for $N=27$, in agreement with the
instability for $N\ge3$ proved by \citet{cetinlarsen2024}. For words
with longer runs only the parity of Proposition~\ref{cb:prop:parity} is
available, and the fixed points that attract the iteration are not
classified.
\end{remark}

\section{Capital in error that learns}\label{cb:sec:learn}

How long does a mispricing last when the capital that causes it learns
from the record? The answer is given here conditionally on a sandwich
between the mispricing and the posterior mean of the capital in error
(Assumption~\ref{cb:ass:sw}), which is a premise and is not derived
from an equilibrium model in this book. Under it, mean squared
mispricing is bounded below through the time the posterior needs to
reach the hurdle (Theorem~\ref{cb:thm:floor}) and above through the
relative entropy of the truth from the prior predictive law
(Theorem~\ref{cb:thm:ceiling}). The setting is that of the lots of
Section~\ref{sec:q}, with a floor that decays as the pool learns
instead of the constant floor $F_n$ used there.

Lots of information arrive as a stationary marked point process of
intensity $\lambda$, with lifetimes $L$. On each lot a pool of capital
holds a prior $\Pi$ on an offset $b\in\R$ whose true value is $0$, and
observes a record $B$ which under the truth is a standard Brownian
motion in the age $a$ of the lot, independent of $L$; under offset $b$
the pool believes that $B$ has drift $b$. Its posterior mean at age $a$
is
\[
 \beta_a=\frac{\int b\,e^{bB_a-b^2a/2}\,\Pi(db)}
 {\int e^{bB_a-b^2a/2}\,\Pi(db)} .
\]

\begin{assumption}[sandwich]\label{cb:ass:sw}
There is $\kappa>0$ such that the mispricing $m_a$ of a live lot of age
$a$ satisfies $\min\{\beta_a^2,\kappa\}\le m_a^2\le\beta_a^2$.
\end{assumption}

The lower bound says that correcting capital leaves an error of size
$\kappa$ in place, as in Assumption~\ref{cb:ass:h} below, unless the
pool's own error is smaller; the upper bound says that the price errs
by no more than the pool. That the record is $B$, so that the pool does
not learn from the price, is part of the premise. With errors of
different lots orthogonal, Campbell's formula gives the stationary mean
squared mispricing
\[
 \mathsf M=\lambda\,\E\int_0^Lm_a^2\,da .
\]

\begin{theorem}[time to learn and the floor]\label{cb:thm:floor}
Let Assumption~\ref{cb:ass:sw} hold, let
$\tau=\inf\{a:\beta_a^2\le\kappa\}$ and suppose $\beta_0>\sqrt\kappa$.
Then $\mathsf M\ge\lambda\kappa\,\E\min\{L,\tau\}$. Moreover:
\begin{enumerate}
\item[(a)] if $\Pi=(1-F_0)\delta_{\sqrt s}+F_0\delta_0$ with
 $\kappa<s$, then $\E\tau=2h/s$ with
 $h=\operatorname{logit}(1-F_0)-\operatorname{logit}\sqrt{\kappa/s}>0$;
\item[(b)] if $\Pi=N(\mu_0,v_0)$, then
 $\E\tau=(\mu_0-\sqrt\kappa)/(v_0\sqrt\kappa)$;
\item[(c)] if in addition $L$ is exponential with rate $\nu>0$, then in
 both cases
 \[
 \E\min\{L,\tau\}=\varphi\,\min\{\E\tau,1/\nu\},\qquad
 1-e^{-1/c}\le\varphi\le1,
 \]
 where $c=\frac12+\sqrt{\frac14+2\nu/s}$ in case \textup{(a)} and
 $c=\frac12\bigl(1+\sqrt{1+2\nu/\kappa}\bigr)$ in case \textup{(b)}.
 The lower bound is attained when $\E\tau=1/\nu$.
\end{enumerate}
\end{theorem}

\begin{proof}
Before $\tau$ one has $\beta_a^2>\kappa$, hence $m_a^2\ge\kappa$. In
(a), $\beta_a=\sqrt s\,\varpi_a$, where the log odds of the posterior
weight $\varpi_a$ of $\sqrt s$ are
$\operatorname{logit}(1-F_0)+\sqrt s\,B_a-sa/2$; so $\tau$ is the
hitting time of $-h$ by $\sqrt s\,B_a-sa/2$, with mean $h/(s/2)$. In
(b), $\beta_a=(\mu_0+v_0B_a)/(1+v_0a)$, so $\tau$ is the hitting time
of $-d$ by $B_a-\sqrt\kappa\,a$, where
$d=(\mu_0-\sqrt\kappa)/v_0$, with mean $d/\sqrt\kappa$. For (c),
independence gives $\E\min\{L,\tau\}=(1-\E e^{-\nu\tau})/\nu$, and the
Laplace transform of the hitting time of a level by a Brownian motion
with drift gives $\E e^{-\nu\tau}=e^{-(c-1)h}$ in (a) and
$\E e^{-\nu\tau}=e^{-d(\sqrt{\kappa+2\nu}-\sqrt\kappa)}$ in (b). In
both cases the exponent is proportional to $\E\tau$, say
$\vartheta\,\E\tau$. The quotient
$(1-e^{-\vartheta\E\tau})/(\nu\min\{\E\tau,1/\nu\})$ decreases in
$\E\tau$ up to $1/\nu$ and increases afterwards, and it is at most $1$
because $\E\min\{L,\tau\}\le\min\{\E L,\E\tau\}$. At $\E\tau=1/\nu$ the
exponent is $(c-1)s/(2\nu)$ in (a) and
$(\kappa/\nu)(\sqrt{1+2\nu/\kappa}-1)$ in (b); both equal $1/c$,
because $c(c-1)=2\nu/s$ in (a) and $c(c-1)=\nu/(2\kappa)$ in (b).
\end{proof}

\begin{theorem}[ceilings]\label{cb:thm:ceiling}
Let $\Pi$ have bounded support or be Gaussian, and let
Assumption~\ref{cb:ass:sw} hold. Let $\mathrm{KL}_t$ be the relative
entropy of the true law of the record on $[0,t]$ from its prior
predictive law. Then $\E\int_0^t\beta_a^2\,da=2\,\mathrm{KL}_t$, and
$\mathsf M\le2\lambda\,\E\,\mathrm{KL}_L$. For $\Pi=N(\mu_0,v_0)$,
\[
 \mathrm{KL}_t=\tfrac12\log(1+v_0t)
 -\frac{(v_0-\mu_0^2)\,t}{2(1+v_0t)} .
\]
If $\Pi$ has bounded support and $\Pi(\{0\})=F_0>0$, then:
\begin{enumerate}
\item[(a)] $\mathsf M\le2\lambda\log(1/F_0)$ for every law of the
 lifetime;
\item[(b)] for every $\epsilon>0$ the set of ages
 $\{a<L:m_a^2>2\epsilon\}$ has expected length at most
 $\log(1/F_0)/\epsilon$;
\item[(c)] if arrivals are Poisson with independent marks, the
 stationary probability that every live lot has $m^2\le2\epsilon$ is
 at least $F_0^{\lambda/\epsilon}$.
\end{enumerate}
\end{theorem}

\begin{proof}
The density of the predictive law with respect to Wiener measure on
$[0,t]$ is
\[
 Z_t=\int e^{bB_t-b^2t/2}\,\Pi(db)
 =\exp\Bigl(\int_0^t\beta\,dB-\frac12\int_0^t\beta^2\,da\Bigr).
\]
Under
either hypothesis $\E\int_0^t\beta^2<\infty$, the stochastic integral
has mean zero, and $\mathrm{KL}_t=-\E\log Z_t=\frac12\E\int_0^t\beta^2$.
The bound on $\mathsf M$ follows from $m^2\le\beta^2$ and the
independence of $L$ and $B$. In the Gaussian case
$\E\beta_a^2=(\mu_0^2+v_0^2a)/(1+v_0a)^2$, which integrates to the
stated formula. An atom at zero gives $Z_t\ge F_0$, hence
$\mathrm{KL}_t\le\log(1/F_0)$ and (a). The set in (b) is contained in
$\{a<L:\beta_a^2>2\epsilon\}$, whose length is at most
$\int_0^L\beta^2/(2\epsilon)$. For (c), the number of live lots with
$m^2>2\epsilon$ at a given date is Poisson with mean $\lambda$ times
the expected length in (b).
\end{proof}

\begin{lemma}[a Laplace transform]\label{cb:lem:sech}
Let $s>0$, $\nu>0$ and $dz=2s\tanh(z/2)\,dt+2\sqrt s\,dW$. The function
\[
 f(z)=\operatorname{sech}(z/2)\,e^{-\kappa_\nu z},\qquad
 \kappa_\nu=\sqrt{\tfrac14+\tfrac{\nu}{2s}},
\]
solves $2sf''+2s\tanh(z/2)f'=\nu f$ with $f(0)=1$ and $0<f\le1$ on
$[0,\infty)$, and the hitting time $\tau_0$ of zero satisfies
$\E e^{-\nu\tau_0}=f(|z_0|)$.
\end{lemma}

\begin{proof}
With $\mathsf g=\operatorname{sech}(z/2)$ one has
$\mathsf g'=-\frac12\tanh(z/2)\,\mathsf g$ and
$\mathsf g''=(\frac12\tanh^2(z/2)-\frac14)\,\mathsf g$, whence
$f'=-(\frac12\tanh(z/2)+\kappa_\nu)f$ and
$f''=(\frac12\tanh^2(z/2)+\kappa_\nu\tanh(z/2)+\kappa_\nu^2-\frac14)f$.
So $2sf''+2s\tanh(z/2)f'=2s(\kappa_\nu^2-\frac14)f=\nu f$. For
$z_0>0$ the process $e^{-\nu t}f(z_t)$ is a bounded martingale up to
$\tau_0$, and it tends to zero on $\{\tau_0=\infty\}$; optional
stopping gives the claim, and the case $z_0<0$ follows from the
symmetry $z\mapsto-z$.
\end{proof}

The process $z$ of the lemma is the log odds of a two-point prior on
$\{\sqrt s,-\sqrt s\}$ under its own predictive law, and $\tau_0$ is
the first time at which the two hypotheses are equally likely. The
lemma is recorded for that use. It is not a statement about an
equilibrium of information acquisition, and none is claimed here.

\section{Floors from a fixed fee and from occupancy}\label{cb:sec:fee}

The floor $F_n=\min\{s_n,2k_n/\bar T_n\}$ of Section~\ref{sec:q} comes
from Theorem~M of Chapter~\ref{sec:law} for price-taking capital that
pays a flow cost. This section asks what replaces it when the cost is a
fixed fee and the informed unit moves the price. In a static model with
linear impact the answer is an explicit hurdle
(Theorem~\ref{cb:thm:ff}), which does not vanish as the unit's wealth
grows. The occupancy statements of Section~\ref{sec:q} are then shown
to need only a per-lot hurdle and a stationary arrival process, not
Poisson arrivals (Theorem~\ref{cb:thm:occ}). A model of the fee market
and a dynamic version are not given.

\emph{One lot with static impact.} A pool in error holds money wealth
$D>0$; a total informed position $Q$ leaves the error
$m=e-\ell Q$, with $\ell=1/D$ and $s=e^2$. An informed unit with risk
aversion $A>0$ and fee $k>0$ has certainty equivalent
$Qm-AQ^2/2-k$ if it trades and $0$ otherwise. Define
\[
 \kappa_S(k,A,\ell)=k\,\frac{(\ell+A)^2}{\ell+A/2},\qquad
 k\max\{\ell+A,\,2A\}\le\kappa_S(k,A,\ell)\le2k(\ell+A).
\]

\begin{theorem}[fixed fee]\label{cb:thm:ff}
\begin{enumerate}
\item[(a)] A single unit that accounts for its impact trades if and
 only if $s\ge2k(2\ell+A)$, weakly at equality. If it trades, it
 removes at most half of the error, and in all cases
 $m^2\ge\min\{s,\kappa_S(k,A,\ell)\}$. For $A=\gamma/W$ the hurdle
 $\kappa_S$ decreases in the wealth $W$ to $k\ell=k/D$, and
 $\kappa_S\to2Ak$ as $\ell\to0$.
\item[(b)] Let the residual error be any function $m(Q)$ of the
 position, and let $Q\ne0$ be a position at which the unit does not
 lose, $Qm(Q)-AQ^2/2\ge k$. Then $m(Q)^2\ge2Ak$. If moreover $Q>0$
 maximises the certainty equivalent and $m$ has a left derivative
 $-\ell_-\le0$ at $Q$, then $m(Q)^2\ge\kappa_S(k,A,\ell_-)$. The case
 $Q<0$ is symmetric.
\item[(c)] With finitely many units $(k_i,A_i)$ and
 $m=e-\ell\sum_iQ_i$, a pure equilibrium exists, and in every pure
 equilibrium either no unit trades and $m^2=s$, or
 $m^2\ge\max_i\kappa_S(k_i,A_i,\ell)$ over the units that trade.
\end{enumerate}
\end{theorem}

\begin{proof}
(a) The certainty equivalent $Qe-(\ell+A/2)Q^2-k$ is maximal at
$Q^\ast=e/(2\ell+A)$ with value $s/(2(2\ell+A))-k$, and then
$m=e(\ell+A)/(2\ell+A)$. Without trade $m^2=s$; with trade
$m^2\ge2k(\ell+A)^2/(2\ell+A)=\kappa_S$. The quotient
$(\ell+A)^2/(\ell+A/2)$ has derivative
$(\ell+A)(3\ell+A)/(2(\ell+A/2)^2)>0$ in $A$, which gives the
monotonicity in $W$; the limits and the two-sided bound on $\kappa_S$
are elementary.

(b) $Qm\ge k+AQ^2/2\ge\sqrt{2Ak}\,|Q|$. If $Q>0$ is optimal, the left
derivative of $q\mapsto qm(q)-Aq^2/2$ at $Q$ is nonnegative, that is
$m(Q)=rQ$ with $r\ge\ell_-+A$. Optimality against not trading gives
$(r-A/2)Q^2\ge k$, so $m^2\ge kr^2/(r-A/2)$, which increases in
$r\ge A$.

(c) Every unit that trades satisfies the first-order condition
$m=(\ell+A_i)Q_i$ and earns $(\ell+A_i/2)Q_i^2-k_i\ge0$, so
$m^2\ge\kappa_S(k_i,A_i,\ell)$. For existence, the function
\[
 \Phi(Q)=\sum_i\Bigl[eQ_i-\bigl(\ell+\tfrac{A_i}2\bigr)Q_i^2
 -k_i\mathbf 1_{\{Q_i\ne0\}}\Bigr]-\ell\sum_{i<j}Q_iQ_j
\]
changes under a unilateral move by exactly the change of the mover's
certainty equivalent. It is upper semicontinuous and tends to $-\infty$
at infinity, because its quadratic part is
$-\frac\ell2(\sum_iQ_i)^2-\frac12\sum_i(\ell+A_i)Q_i^2$. A maximiser
exists and is an equilibrium.
\end{proof}

\emph{Occupancy.} Lots arrive as a stationary marked point process of
intensity $\lambda$ with lifetimes $L_n$ and sizes $s_n>0$; $\E^0$
denotes the law of a typical lot, $\E^0L<\infty$, and $N_t$ is the
number of live lots. Errors of different lots are orthogonal and
$g_t=\frac12\sum_{\mathrm{live}}m_n^2$.

\begin{assumption}[per-lot hurdle]\label{cb:ass:h}
A live lot has $m_n^2\ge\min\{s_n,\kappa_n\}$, where the mark
$\kappa_n$ is positive.
\end{assumption}

For price-taking capital whose maximised money gain rate from being
right about the lot is $m^2/(2A_u)$ and whose cost is a flow $C_u$, the assumption holds with $\kappa_n=2\inf_uA_uC_u$, and
$\min\{s_n,\kappa_n\}$ is then the floor $F_n$ of
Section~\ref{sec:q}. With an intertemporal hedging demand the
gain rate has another form and this value is not implied. For a unit
with a fixed fee, Theorem~\ref{cb:thm:ff} gives the hurdle in the
static model.

\begin{theorem}[occupancy]\label{cb:thm:occ}
Under Assumption~\ref{cb:ass:h}:
\begin{enumerate}
\item[(a)] the price is exact only when no lot is live; for Poisson
 arrivals with independent lifetimes the stationary probability of
 this event is $e^{-\lambda\E^0L}$;
\item[(b)] $\E\sum_{\mathrm{live}}m_n^2
 \ge\lambda\,\E^0\bigl[L\min\{s,\kappa\}\bigr]$;
\item[(c)] if $0\le\epsilon<\frac12\operatorname{ess\,inf}
 \min\{s,\kappa\}$, then $g_t\le\epsilon$ if and only if $N_t=0$;
\item[(d)] $1-\lambda\E^0L\le\Pr(N_0=0)$, and if $\E N_0^2<\infty$,
 then $\Pr(N_0=0)\le1-(\lambda\E^0L)^2/\E N_0^2$.
\end{enumerate}
\end{theorem}

\begin{proof}
(a) and (c) follow from the assumption, $s_n>0$ and orthogonality; the
Poisson value is the probability that an infinite-server queue is
empty. (b) is Campbell's formula. In (d), $\E N_0=\lambda\E^0L$; the
lower bound is Markov's inequality and the upper bound is
$\Pr(N_0>0)\ge(\E N_0)^2/\E N_0^2$, by the Cauchy--Schwarz inequality.
\end{proof}

Parts (a) and (b) are in Section~\ref{sec:q} for Poisson arrivals with
the floor $F_n$. What is added is that (b), (c) and (d) hold for every
stationary arrival process, that (c) identifies the dates of a small
aggregate error with the empty dates, and that (d) bounds the
frequency of such dates without a model of the arrivals.

\section{Error time of a learning market}\label{cb:sec:errtime}

For how long is a market that learns from its own record in error by
more than a fixed amount? The record is a diffusion with a feedback
from the posterior mean, and the error time is the time during which
the posterior mean lies outside $[-1,1]$. If the prior puts mass
$e^{-L}$ on a window of acceptable values $\pm t$, $t<1$, and all other
mass on one side, the expected error time is at most
$2L/k+O(1)$ with an explicit constant $k$, and $2/k$ is sharp
(Theorem~\ref{cb:thm:decoy}, Proposition~\ref{cb:prop:sharp}). When the
feedback is strong enough that $(2\gamma-1)t>1$ and the window is one
point, the expected error time is infinite
(Theorem~\ref{cb:thm:inf}), and the error time spent before the window
is found is not of order $L$ uniformly
(Theorem~\ref{cb:thm:pre}). An upper bound of the form $2L/k+o(L)$ for
symmetric windows with mass on both sides, and any bound on a finite
horizon when $(2\gamma-1)t>1$, are not proved.

Let $\gamma\ge1$, $h=2\gamma-1$, $B>0$, and let $\Pi$ be a probability
law on $[-B,B]$. Define the posterior weights, mean and variance
\[
 \omega_\tau(db)\propto e^{bX_\tau-b^2\tau/2}\,\Pi(db),\qquad
 m_\tau=\int b\,\omega_\tau(db),\qquad
 V_\tau=\int b^2\omega_\tau(db)-m_\tau^2 ,
\]
and let the record solve
\[
 dX_\tau=d\tilde B_\tau-(\gamma-1)\,m_\tau\,d\tau,\qquad X_0=0,
\]
with $\tilde B$ a standard Brownian motion. The drift is bounded and
Lipschitz in $X$, so the solution exists and is unique. For
$\gamma=1$ the record is pure noise and $m$ is the posterior mean
$\beta$ of Section~\ref{cb:sec:learn}; for $\gamma>1$ the record is
pushed against the current posterior mean. The feedback term is taken
as given: its derivation from a market with relative risk aversion
$\gamma$, in the setting of the satellite results of
Section~\ref{sec:satellites}, is not part of this section. The
\emph{error time} is
\[
 \mathcal T=\int_0^\infty\mathbf 1_{\{|m_\tau|>1\}}\,d\tau .
\]
For $t\in(0,1)$ put $k=(1-t)(h+t)$. The points $\pm t$ are the
\emph{window}, with prior weights $a_\pm=\Pi(\{\pm t\})$. Bayes'
formula and It\^o's formula give, for every atom $b$ of $\Pi$,
\begin{equation}\label{cb:eq:weights}
 d\omega_\tau(\{b\})=\omega_\tau(\{b\})\,(b-m_\tau)\,
 \bigl(d\tilde B_\tau-\gamma m_\tau\,d\tau\bigr),\qquad
 dm_\tau=V_\tau\bigl(d\tilde B_\tau-\gamma m_\tau\,d\tau\bigr).
\end{equation}

\begin{theorem}[one-sided decoys]\label{cb:thm:decoy}
Let $1\le\gamma\le2$, let $\Pi$ be carried by $\{-t\}\cup[t,B]$ with
$B>1$, and let $a_+\ge a_-$ and $a_+>0$. With $L=-\log(a_++a_-)$,
\[
 \frac k2\,\E\,\mathcal T\le-\log a_++\log\frac{B+t}{2t}
 \le L+\log2+\log\frac{B+t}{2t}.
\]
\end{theorem}

\begin{proof}
Let $S=m+t$ and $\Theta=S/\omega(\{t\})$, the $\omega$-integral of
$b+t\ge0$ divided by the weight of $t$. Then $S>0$, $\Theta\ge2t$ and
$\Theta_0\le(B+t)/a_+$. For a positive mixture
$Z=\int c(b)\,e^{bX-b^2\tau/2}\,\Pi(db)$ with tilted mean $\hat b$ one
has $d\log Z=\hat b\,dX-\frac12\hat b^2\,d\tau$. Applying this to the
numerator of $\Theta$, whose tilted mean is $m+V/S$, and to its
denominator, whose tilted mean is $t$, the process $\Psi=\log\Theta$
has a bounded diffusion coefficient and drift $-\frac12\mathsf D$ with
\[
 \mathsf D=\Bigl(m-t+\frac VS\Bigr)\Bigl(hm+t+\frac VS\Bigr)
 =\varphi(m)+2\gamma m\,\frac VS+\frac{V^2}{S^2},\qquad
 \varphi(m)=(m-t)(hm+t).
\]
We show $\mathsf D\ge k\,\mathbf 1_{\{|m|>1\}}$. Since $m>-t>-1$, the
indicator is that of $\{m>1\}$. Every point of the support has
$|b|\ge t$, so $V\ge t^2-m^2=(t-m)S$. For $m\ge t$, $\mathsf D$
increases in $V\ge0$, so $\mathsf D\ge\varphi(m)\ge0$, and $\varphi$
increases on $[t,\infty)$ with $\varphi(1)=k$. For $-t<m<t$,
$\mathsf D$ is a quadratic in $r=V/S$ with roots $t-m$ and $-hm-t$,
and $r\ge t-m$; the first root is the larger one, because
$t-m\ge-hm-t$ is $2t\ge-2(\gamma-1)m$, which holds for $m\ge0$ and,
since $\gamma\le2$ and $|m|<t$, for $m<0$. Hence $\mathsf D\ge0$. So
$\Psi-\log(2t)\ge0$ is a supermartingale with drift at most
$-\frac k2\mathbf 1_{\{|m|>1\}}$, and
$\frac k2\,\E\int_0^{\tau}\mathbf 1_{\{|m|>1\}}\le\Psi_0-\log(2t)$ for
every $\tau$. The second inequality is $a_+\ge\frac12(a_++a_-)$.
\end{proof}

\begin{proposition}[the constant $2/k$ is sharp]\label{cb:prop:sharp}
Let $\gamma\ge1$, $1<b\le B$ and
$\Pi_L=e^{-L}\delta_t+(1-e^{-L})\delta_b$. Then
\[
 \liminf_{L\to\infty}\frac{\E\,\mathcal T}{L}
 \ge\frac{2}{(b-t)(hb+t)},
\]
and the right side tends to $2/k$ as $b\downarrow1$. For
$1\le\gamma\le2$ Theorem~\ref{cb:thm:decoy} gives
$\limsup_{L\to\infty}\E\,\mathcal T/L\le2/k$ for these priors.
\end{proposition}

\begin{proof}
By \eqref{cb:eq:weights} the log odds $\mathsf y$ of $b$ against $t$
start at $L+\log(1-e^{-L})$ and satisfy
$d\mathsf y=(b-t)\,d\tilde B
-(b-t)\bigl[(\gamma-1)m+\frac{b+t}2\bigr]d\tau$. Since $m\le b$,
$\mathsf y_\tau\ge\mathsf y_0+(b-t)\tilde B_\tau-\mu\tau$ with
$\mu=(b-t)(hb+t)/2$. The event $\{m>1\}$ is
$\{\mathsf y>\operatorname{logit}((1-t)/(b-t))\}$, a fixed level. For
every $\eta\in(0,1)$ the lower bound stays above this level on
$[0,(1-\eta)L/\mu]$ with probability tending to one as $L\to\infty$.
\end{proof}

\begin{lemma}[stationary outer pair]\label{cb:lem:outer}
Let $\gamma>1$, $b>1$ and $t\in[0,1)$, and let $\pi_b$ be the
stationary law of $m$ for a prior carried by $\{-b,b\}$ with both
weights positive. Then $\E_{\pi_b}m^2=b^2/h$ and
\[
 k\,\pi_b(|m|>1)\le\frac{k\,b^2}{h}\le b^2-t^2 .
\]
\end{lemma}

\begin{proof}
Here $m=b\tanh(bX+c_0)$ with $c_0$ half the prior log odds, so $X$ has
stationary density proportional to
$\cosh^{-2(\gamma-1)}(bX+c_0)$. Since
$\int\operatorname{sech}^{p+2}=\frac p{p+1}\int\operatorname{sech}^p$
with $p=2(\gamma-1)$, the stationary mean of $\tanh^2(bX+c_0)$ is
$1/(p+1)=1/h$, and the first inequality is Markov's. The derivative in
$t$ of $(b^2-t^2)/k(t)$ has the sign of
$(b^2-t^2)(\gamma-1+t)-t(1-t)(h+t)$, which is at least
$(1-t^2)(\gamma-1+t)-t(1-t)(h+t)=(\gamma-1)(1-t)^2$. So the quotient is
at least its value $b^2/h$ at $t=0$.
\end{proof}

\begin{theorem}[infinite error time when $ht>1$]\label{cb:thm:inf}
Let $ht>1$, $t<1$, $L>0$, $1<b<\min\{B,ht\}$ and
$\Pi=(1-e^{-L})\delta_b+e^{-L}\delta_{-t}$. Then
$\mathcal T=\infty$ almost surely. Hence for $ht>1$ there is no finite
bound on $\E\,\mathcal T$ that is uniform over priors with window mass
at least $e^{-L}$.
\end{theorem}

\begin{proof}
Let $\mathsf u=\omega(\{b\})$, so that $m=-t+(b+t)\mathsf u$. By
\eqref{cb:eq:weights},
$d\mathsf u=(b+t)\,\mathsf u(1-\mathsf u)\,
(d\tilde B-\gamma m\,d\tau)$. The scale density of this diffusion on
$(0,1)$ is $\mathsf u^{-p-1}(1-\mathsf u)^{-q-1}$ and its speed density
is proportional to $\mathsf u^{p-1}(1-\mathsf u)^{q-1}$, where
\[
 p=\frac{ht-b}{b+t}>0,\qquad q=\frac{hb-t}{b+t}>0 .
\]
So $\mathsf u$ is positive recurrent with invariant law
$\mathrm{Beta}(p,q)$, which gives positive mass to
$\{m>1\}=\{\mathsf u>(1+t)/(b+t)\}$. By the ergodic theorem a positive
fraction of all time is error time.
\end{proof}

The mechanism is that near $m=-t$ the record drifts upwards at rate
$(\gamma-1)t$, and the atom $b$ is closer to that drift than the
window is exactly when $b<ht$.

\begin{theorem}[error time before the window is found]
\label{cb:thm:pre}
Let $ht>1$, $t<1$, $b\in(1,\min\{ht,B\})$, $\varepsilon>0$ with
$d=t+\varepsilon<b$, and
\[
 \Pi_L=\tfrac12(1-e^{-L})(\delta_{-d}+\delta_b)+e^{-L}\delta_{-t}.
\]
For $M>0$ let
$\tau_M=\inf\{\tau:\omega_\tau(\{-t\})\ge e^{-M}\omega_\tau(\{-d\})\}$
and
$\mathcal T_M=\int_0^{\tau_M}\mathbf 1_{\{|m_\tau|>1\}}\,d\tau
\le\mathcal T$. Let $\alpha=(hd-b)/(b+d)$, $\beta=(hb-d)/(b+d)$ and
$\mathsf P(\varepsilon)=\Pr\bigl(\mathsf u>\frac{1+d}{b+d}\bigr)$ for
$\mathsf u\sim\mathrm{Beta}(\alpha,\beta)$. Then for every $M>0$
\[
 \liminf_{L\to\infty}\frac{k\,\E\,\mathcal T_M}{2L}
 \ge\frac{k\,\mathsf P(\varepsilon)}{(b+t)\,\varepsilon},
\]
and the right side tends to infinity as $\varepsilon\downarrow0$.
\end{theorem}

\begin{proof}
Since $\tau_M$ and $\mathcal T_M$ decrease in $M$, it suffices to
prove, for all large $M$, a lower bound that converges to the stated
one as $M\to\infty$. Let
$\mathsf y=\log(\omega(\{b\})/\omega(\{-d\}))$ and
$\mathsf z=\log(\omega(\{-t\})/\omega(\{-d\}))$, so that
$\mathsf y_0=0$, $\mathsf z_0=-L+\log2-\log(1-e^{-L})$ and
\begin{align*}
 d\mathsf z&=\varepsilon\,d\tilde B
 +\varepsilon\bigl(-(\gamma-1)m+\tfrac{d+t}2\bigr)d\tau,\\
 d\mathsf y&=(b+d)\,d\tilde B
 +(b+d)\bigl(-(\gamma-1)m+\tfrac{d-b}2\bigr)d\tau .
\end{align*}
Let $m_2(\mathsf y)=-d+(b+d)e^{\mathsf y}/(1+e^{\mathsf y})$ be the
posterior mean of the pair $\{-d,b\}$. Then
$m-m_2(\mathsf y)=\omega(\{-t\})(-t-m_2(\mathsf y))$, and
$|{-t}-m_2|\le b+t$ because $t>0$; so up to $\tau_M$ one has
$\omega(\{-t\})\le e^{-M}$ and
$|m-m_2(\mathsf y)|\le\delta_M=(b+d)e^{-M}$. Let $\mathsf y^\pm$ solve
the autonomous equations obtained by replacing $m$ with
$m_2(\mathsf y^\pm)\mp\delta_M$, driven by the same $\tilde B$ from
$\mathsf y^\pm_0=0$. The differences $\mathsf y-\mathsf y^\pm$ are
absolutely continuous and $m_2$ is increasing, so comparison gives
$\mathsf y^-\le\mathsf y\le\mathsf y^+$ up to $\tau_M$. In the variable
$\mathsf u=e^{\mathsf y}/(1+e^{\mathsf y})$ the unperturbed pair is the
diffusion of Theorem~\ref{cb:thm:inf} with $d$ in place of $t$, with
invariant law $\mathrm{Beta}(\alpha,\beta)$, $\alpha>0$ because
$hd>ht>b$, and stationary mean $\E m_2=(d-b)/(h-1)$. The perturbed
diffusions have invariant laws
$\mathrm{Beta}(\alpha\pm c_M,\beta\mp c_M)$ with
$c_M=2(\gamma-1)\delta_M/(b+d)$; for large $M$ they are positive
recurrent, and their laws do not depend on $L$. Up to $\tau_M$,
\[
 \mathsf z_\tau\le\mathsf z_0+\varepsilon\tilde B_\tau
 +\varepsilon\int_0^\tau\Bigl(-(\gamma-1)m_2(\mathsf y^-)
 +(\gamma-1)\delta_M+\tfrac{d+t}2\Bigr)d\tau' ,
\]
and by the ergodic theorem the right side grows at the almost sure rate
$\varepsilon\mu_M$, where $\mu_M\to(b-d)/2+(d+t)/2=(b+t)/2$ as
$M\to\infty$. Hence, for every $\eta\in(0,1)$,
$\tau_M>T_L=(1-\eta)L/(\varepsilon\mu_M)$ with probability tending to
one as $L\to\infty$. On $[0,\tau_M]$,
$\{m_2(\mathsf y^-)>1+\delta_M\}\subset\{m>1\}$. The ergodic theorem
for $\mathsf y^-$ and Fatou's lemma give
\[
 \liminf_{L\to\infty}\frac{\E\,\mathcal T_M}{L}
 \ge\frac{1-\eta}{\varepsilon\mu_M}\,
 \Pr\nolimits_{\mathrm{Beta}(\alpha-c_M,\beta+c_M)}
 \bigl(m_2>1+\delta_M\bigr).
\]
Let $\eta\to0$ and $M\to\infty$. As $\varepsilon\downarrow0$,
$\mathsf P(\varepsilon)$ tends to the positive number
$\Pr_{\mathrm{Beta}(p,q)}(\mathsf u>\frac{1+t}{b+t})$ of
Theorem~\ref{cb:thm:inf}.
\end{proof}

\begin{remark}\label{cb:rem:errtime}
At $(\gamma,t,b)=(1.5,0.7,1.2)$, where $ht=1.4$ and $k=0.81$, the right
side of Theorem~\ref{cb:thm:pre} is $0.164$, $0.772$, $6.96$, $68.9$
and $688$ for $\varepsilon=10^{-1},10^{-2},\dots,10^{-5}$ (floating
point evaluation of the Beta tail). Under the prior of
Theorem~\ref{cb:thm:pre} the pair $\{-t,b\}$ is the recurrent pair of
Theorem~\ref{cb:thm:inf}, so $\E\,\mathcal T$ itself is expected to be
infinite; this is not proved here, and the theorem is therefore stated
for the time $\mathcal T_M$ accumulated before the window has gained
relative weight $e^{-M}$. Lemma~\ref{cb:lem:outer} is a stationary
inequality only and is not used in the theorems. Two statements are
not asserted: a finite-horizon upper bound when $ht>1$, and the upper
bound $2L/k+o(L)$ for symmetric windows with decoys on both sides. The
results therefore give the negative half of a dichotomy between
symmetric and asymmetric windows and not the dichotomy.
\end{remark}

\section{A first-order sanction ceiling against odd nonlinear
deviations}\label{cb:sec:ceil}

Section~\ref{ha:app:dev} leaves open how large a bounded sanction must
be to deter all nonlinear deviations, and records first-order values
for particular directions. This section solves a first-order version of
that problem exactly, in a reduced form with two Gaussian coordinates:
the set of caps at which one bounded sanction deters every bounded odd
direction at first order is described by a one-dimensional inequality
(Theorem~\ref{cb:thm:ceil}). At the benchmark parameters the smallest
such cap is about $226.13$, thirty times the value $z_B^\ast$ calibrated
on linear deviations (Numerical result~\ref{cb:num:zstar}). The theorem
concerns first-order scores only. It gives no threshold for a deviation
of positive amplitude, and the reduction of the model of
Chapter~\ref{sec:timing} to the two-coordinate score is not derived in
this book.

Let $X,Y$ be independent standard Gaussian variables, $q_1,q_2>0$, and
for a bounded odd function $g$ let
\[
 \Lambda_g(x,y)=q_1\,x\,g(y)
 +q_2\bigl(y\,g(y)-\E[Yg(Y)]\bigr).
\]
The function $\Lambda_g$ plays the role of the first-order likelihood
score of a deviation in the direction $g$, and $\E[Yg(Y)]$ that of its
first-order gain. For a cap $Z>0$ and a budget $\mathsf B>0$ let
$\mathcal C(Z,\mathsf B)$ be the set of measurable
$F:\R^2\to[0,Z]$ with $\E F(X,Y)\le\mathsf B$ and
\[
 \E\bigl[F\,\Lambda_g\bigr]\ge\E[Yg(Y)]\qquad
 \text{for every bounded odd $g$ with }\E[Yg(Y)]>0 .
\]
Let $\mathsf H(a)=Z\,\varphi(\Phi^{-1}(1-a/Z))$ for $0<a<Z$ and
$\mathsf H(0)=\mathsf H(Z)=0$, where $\varphi$ and $\Phi$ are the
standard normal density and distribution function. By the
Neyman--Pearson lemma, $\mathsf H(a)$ is the largest value of
$|\E[Xf(X)]|$ over measurable $f:\R\to[0,Z]$ with $\E f(X)=a$; it is
concave, and increasing on $[0,Z/2]$. For $y\ge0$ and
$0\le\mathsf b\le\mathsf B$ let
\[
 p_Z^{\mathsf b}(y)=\inf\bigl\{a\in[0,Z]:\ q_1\mathsf H(a)
 \ge y\,|1-q_2(a-\mathsf b)|\bigr\},\qquad p_Z=p_Z^{\mathsf B}.
\]

\begin{theorem}[exact one-dimensional criterion]\label{cb:thm:ceil}
Let $\mathsf B>0$ and $Z>2(\mathsf B+1/q_2)$. Then
$\mathcal C(Z,\mathsf B)\ne\emptyset$ if and only if
\[
 \E\,p_Z(|Y|)\le\mathsf B .
\]
In that case there is $F\in\mathcal C(Z,\mathsf B)$ with
$\E[F\Lambda_g]=\E[Yg(Y)]$ for all bounded odd $g$. The set
$\mathcal C(Z,\mathsf B)$ increases with $Z$, so the admissible caps
form a half-line.
\end{theorem}

\begin{proof}
\emph{Necessity.} Let $F\in\mathcal C(Z,\mathsf B)$. Replacing
$F(x,y)$ by $\frac12(F(x,y)+F(-x,-y))$ preserves all constraints,
because $\Lambda_g(-x,-y)=\Lambda_g(x,y)$. Then
$a(y)=\E F(X,y)$ is even, $b_1(y)=\E[XF(X,y)]$ is odd, and with
$\mathsf b=\E F\le\mathsf B$,
\[
 \E[F\Lambda_g]-\E[Yg(Y)]=\E\bigl[g(Y)\,r(Y)\bigr],\qquad
 r(y)=q_1b_1(y)+q_2\,y\,(a(y)-\mathsf b)-y .
\]
The linear functional $g\mapsto\E[g(Y)r(Y)]$ on bounded odd functions
is nonnegative on the half-space $\{\E[Yg(Y)]>0\}$, hence vanishes on
the hyperplane $\{\E[Yg(Y)]=0\}$ and is a nonnegative multiple of
$g\mapsto\E[Yg(Y)]$. As $r$ is odd, $r(y)=\chi y$ almost everywhere
with $\chi\ge0$. Since $|b_1(y)|\le\mathsf H(a(y))$, for almost every
$y>0$
\[
 q_1\mathsf H(a(y))\ge y\,\bigl|1+\chi-q_2(a(y)-\mathsf b)\bigr| .
\]
This implies $a(y)\ge p_Z^{\mathsf b}(y)$: if
$a(y)\le\mathsf b+1/q_2$, the right side does not increase when $\chi$
is replaced by $0$, and
$p_Z^{\mathsf b}(y)\le\mathsf b+1/q_2$ always, because the defining
inequality holds at $a=\mathsf b+1/q_2<Z$. Taking expectations,
$\E\,p_Z^{\mathsf b}(|Y|)\le\mathsf b$. Now let
$\mathsf b<\mathsf b'\le\mathsf B$. On $[0,\mathsf b'+1/q_2]$ the
function $\mathsf H$ increases, since $\mathsf B+1/q_2<Z/2$, so
$a\mapsto q_1\mathsf H(a)-y(1-q_2(a-\mathsf b))$ increases there and
$p_Z^{\mathsf b}(y)$ is its first zero. Raising $\mathsf b$ lowers this
function, and raising $\mathsf b$ and $a$ by the same amount does not
lower it. Hence
\[
 p_Z^{\mathsf b}\le p_Z^{\mathsf b'}
 \le p_Z^{\mathsf b}+(\mathsf b'-\mathsf b),
\]
so $\mathsf b\mapsto\E\,p_Z^{\mathsf b}(|Y|)-\mathsf b$ is
nonincreasing on $[0,\mathsf B]$, and
$\E\,p_Z(|Y|)\le\mathsf B$.

\emph{Sufficiency.} For each $y\ge0$ the set of $a\in[0,Z]$ with
$q_1\mathsf H(a)\ge y\,|1-q_2(a-\mathsf B)|$ is an interval, by
concavity of the difference, and contains $p_Z(y)$ and
$\mathsf B+1/q_2$. The convex combinations
$(1-\vartheta)p_Z(y)+\vartheta(\mathsf B+1/q_2)$ have mean at most
$\mathsf B$ at $\vartheta=0$ and above $\mathsf B$ at $\vartheta=1$, so
some $\vartheta$ gives a measurable $a(|y|)$ in the interval with
$\E\,a(|Y|)=\mathsf B$. For $y\in\R$ put
$\beta_1(y)=y\,(1-q_2(a(|y|)-\mathsf B))/q_1$, so that
$|\beta_1(y)|\le\mathsf H(a(|y|))$, and let $F(\cdot,y)$ be the mixture
of $Z\mathbf 1_{\{x>c\}}$ and $Z\mathbf 1_{\{x<-c\}}$, with
$Z(1-\Phi(c))=a(|y|)$, whose weights give
$\E[XF(X,y)]=\beta_1(y)$. Then $\E F=\mathsf B$ and $r\equiv0$, so
$\E[F\Lambda_g]=\E[Yg(Y)]$ for every bounded odd $g$. Monotonicity in
$Z$ is immediate from the definition.
\end{proof}

\begin{numresult}[the benchmark]\label{cb:num:zstar}
Let $\mathsf B=0.069676862997311709$, the budget of
Section~\ref{ha:app:dev}, and
\[
 q_1=3.11348261007944622,\qquad q_2=0.519934732255679085 .
\]
Then $2(\mathsf B+1/q_2)=3.98599$, and evaluation of
$\E\,p_Z(|Y|)-\mathsf B$ by quadrature at $30$ digits gives a sign
change at
\[
 Z^\ast=226.12839 ,
\]
with $\E\,p_Z(|Y|)=0.0743037$, $0.0703162$ and $0.0659384$ at
$Z=100$, $200$ and $500$. By Theorem~\ref{cb:thm:ceil}, $Z^\ast$ is the
infimum of the caps $Z$ with
$\mathcal C(Z,\mathsf B)\ne\emptyset$. For a single direction the
Neyman--Pearson lemma gives the smallest cap directly: for $g(y)=y$ it
is $7.643619099703$, with multiplier $11.01649093227$, and for
$g=\operatorname{sign}$ it is $206.82776$. These are floating-point
values and not interval enclosures; two independent implementations
agree on $Z^\ast$ to $10^{-9}$, and two further ones of lower accuracy
give $226.128389$ and $226.12840$.
\end{numresult}

\begin{remark}\label{cb:rem:ceil}
The value and the multiplier for $g(y)=y$ coincide, to the thirteen
digits computed, with $z_B^\ast$ and $\kappa^\ast$ of
Section~\ref{ha:app:dev}. This identifies $(q_1,q_2,\mathsf B)$ as the
parameters of the stationary benchmark; the two coefficients are taken
from the computation behind that section and have not been derived
again here. The single direction $g=\operatorname{sign}$ already
requires a cap of $206.8$, because $\Lambda_{\operatorname{sign}}$ has
Gaussian tails. Three cautions apply. The directions are bounded and
odd, and enter through $\Lambda_g$ alone. The directions of
Remark~\ref{ha:rem:tangent} have vanishing linear component and are
unbounded, so they are not among the directions constrained here; the
enclosures recorded there concern a different first-order ratio, and
they neither bound $Z^\ast$ nor are bounded by it. And the
finite-amplitude Certificate~\ref{ha:cert:nonlin} is unaffected:
whether a
bounded sanction of any size deters all admissible deviations of
positive amplitude remains open.
\end{remark}

\par\endgroup

\backmatter

\end{document}